\documentclass[11pt]{article}
\usepackage[T1]{fontenc}
\usepackage[utf8]{inputenc}
\usepackage{lmodern}
\usepackage[margin=1in]{geometry}
\usepackage{amsmath,amssymb,amsthm,mathtools}
\usepackage{enumitem}
\usepackage{booktabs,longtable,array,tabularx}
\usepackage{xcolor}
\usepackage[most]{tcolorbox}
\usepackage{microtype}
\usepackage[colorlinks=true,linkcolor=blue!45!black,citecolor=green!35!black,urlcolor=blue!45!black]{hyperref}
\usepackage[capitalise,noabbrev,nameinlink]{cleveref}

\allowdisplaybreaks[2]
\theoremstyle{plain}
\newtheorem{theorem}{Theorem}[section]
\newtheorem{proposition}[theorem]{Proposition}
\newtheorem{lemma}[theorem]{Lemma}
\newtheorem{corollary}[theorem]{Corollary}
\theoremstyle{definition}
\newtheorem{definition}[theorem]{Definition}
\newtheorem{example}[theorem]{Example}
\newtheorem{remark}[theorem]{Remark}
\newtheorem{problem}[theorem]{Problem}

\crefname{theorem}{Theorem}{Theorems}
\crefname{proposition}{Proposition}{Propositions}
\crefname{lemma}{Lemma}{Lemmas}
\crefname{corollary}{Corollary}{Corollaries}
\crefname{definition}{Definition}{Definitions}
\crefname{example}{Example}{Examples}
\crefname{remark}{Remark}{Remarks}
\crefname{problem}{Problem}{Problems}
\crefname{question}{Question}{Questions}
\crefname{conjecture}{Conjecture}{Conjectures}
\crefname{algorithm}{Algorithm}{Algorithms}
\crefname{section}{Section}{Sections}
\crefname{appendix}{Appendix}{Appendices}
\crefname{equation}{}{}
\crefname{table}{Table}{Tables}

\numberwithin{equation}{section}

\newtcolorbox{headline}{enhanced,breakable,colback=black!5,colframe=black!5,
  boxrule=0pt,sharp corners,left=7pt,right=7pt,top=1pt,bottom=3pt,
  before skip=11pt,after skip=11pt,
  borderline west={2.2pt}{0pt}{black!65},
  overlay unbroken and first={\node[anchor=east,font=\large] at ([xshift=-5pt,yshift=-11pt]frame.north west) {$\bigstar$};}}

\newcommand{\N}{\mathbb{N}}
\newcommand{\Z}{\mathbb{Z}}
\newcommand{\Q}{\mathbb{Q}}
\newcommand{\R}{\mathbb{R}}
\newcommand{\C}{\mathbb{C}}
\newcommand{\F}{\mathbb{F}}
\newcommand{\PP}{\mathbb{P}}
\newcommand{\A}{\mathbb{A}}
\newcommand{\one}{\mathbf{1}}                 
\newcommand{\tR}{\widetilde{R}}               
\newcommand{\poly}{\operatorname{poly}}
\newcommand{\polylog}{\operatorname{polylog}}

\newcommand{\rank}{\operatorname{rank}}
\newcommand{\Spec}{\operatorname{Spec}}

\newcommand{\Hom}{\operatorname{Hom}}
\newcommand{\End}{\operatorname{End}}
\newcommand{\Sym}{\operatorname{Sym}}
\newcommand{\GL}{\operatorname{GL}}

\newcommand{\Frac}{\operatorname{Frac}}
\newcommand{\im}{\operatorname{im}}
\newcommand{\coker}{\operatorname{coker}}
\newcommand{\diag}{\operatorname{diag}}
\newcommand{\supp}{\operatorname{supp}}
\newcommand{\spn}{\operatorname{span}}
\newcommand{\tr}{\operatorname{tr}}
\newcommand{\codim}{\operatorname{codim}}

\newcommand{\Hilb}{\operatorname{Hilb}}

\newcommand{\lcm}{\operatorname{lcm}}
\newcommand{\per}{\operatorname{per}}

\newcommand{\id}{\mathrm{id}}
\newcommand{\abs}[1]{\lvert #1\rvert}
\newcommand{\norm}[1]{\lVert #1\rVert}
\newcommand{\ceil}[1]{\lceil #1\rceil}
\newcommand{\floor}[1]{\lfloor #1\rfloor}
\newcommand{\NP}{\mathsf{NP}}
\newcommand{\NE}{\mathsf{NE}}
\newcommand{\NEXP}{\mathsf{NEXP}}
\newcommand{\Ppoly}{\mathsf{P}/\mathsf{poly}}
\newcommand{\VP}{\mathsf{VP}}
\newcommand{\VNP}{\mathsf{VNP}}
\newcommand{\NTIME}{\mathsf{NTIME}}

\newcommand{\SIZE}{\mathsf{SIZE}}
\newcommand{\QuasiNP}{\mathsf{QuasiNP}}
\newcommand{\EMAJ}{\mathsf{EMAJ}}

\title{Coefficient-space computation and arithmetic tensor complexity\\[4pt]
\large Deterministic algorithms, integral descent, and smoothability}
\author{Karthik Sheshadri}
\date{1 December 2026\thanks{Expanded research preprint, prepared 30 November 2026. The mathematical reductions and finite certificates are presented for independent scrutiny; this is not a claim of a completed external or Lean proof audit. The proofs that the companion research record gave only in its own proof texts are written out in the appendices of complete proofs, and the certificate data are distributed as ancillary files.}}

\begin{document}
\maketitle

\begin{abstract}
We study two kinds of large algebraic objects that have small descriptions: a tensor whose entries lie in a commutative ring, and the array of coefficients of a polynomial given by an arithmetic circuit. For both we ask what can be compared or computed without giving up the arithmetic of the base ring and without writing the object out. The answers bear on fast multiplication in algebras over the integers, on deterministic identity testing and counting, and on circuit lower bounds. These questions lie outside the recently announced resolution of Valiant's conjecture, which is a lower bound for circuits over fields: they concern upper bounds, arithmetic over rings, exact computation, and Boolean circuits.

For tensors, we prove that asymptotic rank, and the cost of producing one tensor from copies of another, do not change under pure extensions of the base ring. We show that the asymptotic spectrum of Strassen over a ring $A$ maps onto the space of bounded multiplicative seminorms of $A$, which is the Berkovich spectrum of $A$ with its trivial norm, and that for matrices the two spaces are homeomorphic. The seminorms with values in $\{0,1\}$ are the ones that come from residue fields. Over a discrete valuation ring this gives an exact formula for comparing weighted diagonal tensors, and an example in which the cost grows like $((1+\sqrt2)/2)^n$ although the fraction field and the residue field both see cost one. We prove that multiplication in a finite free algebra of rank $r$ over an arbitrary ring has asymptotic rank $r$ when the fibers are smoothable and $r\le 10$, and for several families of unbounded rank. We determine which local Hilbert functions $(1,e,\binom{e+1}{2},g)$ with $e\ge5$ contain only smoothable algebras: those with $g\le 3$ or $g\ge\binom{e+2}{3}-e-3$, in characteristic zero and outside a fixed finite set of primes.

For coefficient arrays, we give a deterministic identity test for integer circuits of degree $d$ on an alphabet of size $m$ that runs in time $m^{\varepsilon d}$, up to polynomial factors, for every fixed $\varepsilon>0$. The test uses recent algorithms for contracting tensor networks, and the same method computes exact mixed moments of several arrays. We count the common solutions of polynomially many bilinear conditions over $\F_2$ on the two halves of an $n$-bit input in time $2^{n-\Omega(n/\log n)}$. Over a finite field, where positivity is not available, we decide whether a sum of products along incompatible partitions vanishes in time linear in the largest factor table when the number of groups is fixed, we build exact quotients by a modulus, and we treat several regimes in which the number of groups grows. The unrestricted test in growing degree remains open, and we reduce it to a problem of constructing an explicit generator. From the verifiers we obtain lower bounds for restricted models: integer and rational circuits charged by size and height, an alternative between $\NEXP\not\subseteq\Ppoly$ and a stretched exponential bound for the permanent, and a lower bound for $\QuasiNP$ against an exact majority of parities of products on a fixed split of the input.
\end{abstract}

\setcounter{tocdepth}{1}
\tableofcontents
\clearpage

\section{Introduction}\label{sec:src:1}

The size of an algebraic object and the cost of computing with it can be far apart. The polynomial
\[
\prod_{i=1}^{d}\,(x_{i,1}+\dots+x_{i,m})
\]
has $m^d$ coefficients, all equal to one, and an arithmetic circuit with $O(dm)$ gates. The sum of the squares of its coefficients is $m^d$, and we can compute this number without ever listing the coefficients. The question becomes interesting when a polynomial is assembled from several factorizations that do not fit together, with gates shared between them and with cancellation. Can we still decide whether two such coefficient arrays are equal, check that one array is the entrywise product of two others, or decide that an array vanishes modulo a prime, without writing the arrays down?

There is a parallel question about tensors. A tensor over a field has a rank, and the rank of its tensor powers grows at a rate, the asymptotic rank, which governs the cost of fast bilinear algorithms such as matrix multiplication \cite{Str69}. A decomposition over a field may divide by scalars, and such divisions make no sense over the integers. Even when a tensor over a ring has good decompositions over every field to which the ring maps, these decompositions need not come from one decomposition over the ring. The smallest example is over a discrete valuation ring $V$ with uniformizer $\pi$. The two matrices
\[
T=\begin{pmatrix}1&0\\0&\pi\end{pmatrix},\qquad Q=\begin{pmatrix}1&0\\0&\pi^{2}\end{pmatrix}
\]
are equivalent over the fraction field of $V$, and they have the same reduction over the residue field. Over $V$ itself, producing the $n$th tensor power of $T$ from copies of the $n$th tensor power of $Q$ takes at least $\bigl((1+\sqrt2)/2\bigr)^{n}$ copies. Neither of the two fields sees this.

Both questions are about the cost of working with a large algebraic object while keeping its arithmetic. This paper studies them side by side. The first part is about the rank of tensors over a commutative ring. The second and third parts are about arrays of coefficients given by circuits, over the integers and over finite fields. The fourth part derives lower bounds from the algorithms.

The question about tensors matters because algorithms run over rings. Fast multiplication of matrices, of polynomials and in other algebras is used over the integers, over the integers modulo a power of two, and over other rings in which the scalars of a decomposition over a field are not available. A decomposition that divides by two is of no use modulo a power of two, and one that needs a root of unity is of no use where there is none. So one has to know which bounds on asymptotic rank survive the passage from fields to a ring, and what stands in the way when they do not. The example above shows that there can be an obstruction which no field detects. We shall see that such obstructions are measured by seminorms on the ring, which are the points of its spectrum in the sense of Berkovich \cite{Ber90}, and that for many tensors of interest the bound known over fields does hold over every ring.

The question about coefficient arrays matters because a small circuit is the usual form in which a large object is given. A generating function and the truth table of a computation are arrays that are far longer than their descriptions. Deciding whether such an array is zero is polynomial identity testing. Its derandomization is a central open problem, and it is tied to circuit lower bounds in both directions \cite{KI04}. We ask for more than a decision. The algorithms below return exact numbers, namely norms, moments, counts and quotients by a modulus. Exact numbers are what a verifier needs: checking a guessed description of an array faster than the array can be written out is the step that turns an algorithm into a lower bound, and Part~IV rests on it.

These questions were posed while the conjecture of Valiant \cite{Val79} that $\VP\neq\VNP$ was open, and they have to be read again now that it has been resolved. In November 2026 two manuscripts, each with a formalization in Lean, announced that the permanent has no arithmetic circuits of polynomial size \cite{ClaudeVP26,OpenAIVP26}. The first shows that every circuit for the permanent of an $m\times m$ matrix has more than $m^{c(\log m)^{1/3}}$ gates over every field of characteristic other than two, for a constant $c>0$ and all large $m$, and that the same holds for the Hamiltonian cycle polynomial over every field. As we write, these proofs are being examined by the community, and we take them as given.

A separation of $\VP$ from $\VNP$ is a lower bound on one resource, the size of circuits over a field. It leaves three kinds of question open, and they are the questions of this paper. Firstly, it does not say how to compute with the polynomials that do have small circuits. Lower bounds can be turned into deterministic identity tests by the method of Kabanets and Impagliazzo \cite{KI04}, but a test obtained in this way only decides whether a polynomial vanishes, and its running time depends on the strength of the lower bound, which for now is quasipolynomial. The algorithms of Parts~II and~III compute exact norms, moments, counts and quotients, with explicit exponents. Secondly, the separation is a statement over fields. Computation over the integers, or modulo a composite number, has costs that no field sees. The two matrices above show this for tensors, and heights and carries show it for circuits. The asymptotic rank of a tensor over a ring, and with it the cost of fast multiplication in algebras over the integers, is moreover a question about upper bounds, on which a lower bound for the permanent has no bearing. Thirdly, the separation is not known to imply any lower bound for Boolean circuits. The route to Boolean lower bounds that has reached classes such as $\NEXP$ and $\QuasiNP$ goes through algorithms that beat exhaustive search \cite{Wil13,VW23}, and \cref{src:6.2,src:21:thm1} belong to it. The lower bounds of Part~IV for arithmetic models are also of a different kind from the new ones: they are exponential, they charge the height of the integer constants, and they concern tables that are not known to lie in $\VNP$.

The resolution also changes the status of some statements, and we say so where they occur. An alternative whose arithmetic branch follows from $\VP\neq\VNP$ over the relevant field is now decided by that branch, and it gives no information on Boolean circuits. This applies to the alternative of \cite{CGGM26} described below and to the conditional statements over a finite field in \cref{sec:src:19.3,sec:src:21.10}. It does not apply to \cref{src:19.2}. There the arithmetic branch is a bound $2^{m^{\delta}}$ for the permanent, far above what has been proved, so the theorem now relates the Boolean question to the distance between quasipolynomial and exponential lower bounds for the permanent. After a qualitative separation, the questions that remain are quantitative: how large the lower bounds are, what the exact complexity of particular tensors and polynomials is, and which computations on implicit objects can be carried out. The results of this paper are of this kind.

For tensors over a field, the theory of the asymptotic spectrum, due to Strassen and presented in its modern form by Wigderson and Zuiddam \cite{WZ26}, gives a dual description of asymptotic rank and of asymptotic restriction. A tensor is compared with another by a family of real functions, the spectral characters, that are monotone under restriction, additive under direct sum and multiplicative under tensor product. Over a ring much less is known. Recent work extends the bound $\omega\le 9/4$ for the exponent of matrix multiplication to arbitrary rings \cite{Nav26,ZW26}. We do not claim a new exponent of matrix multiplication. Our subject is the general principles by which rank bounds pass between a ring and its extensions, quotients and fields, and the multiplication tensors of commutative algebras other than matrix algebras. For those, the relevant geometry is that of smoothable algebras and of the Hilbert scheme of points \cite{Fog68,CEVV09}: over an algebraically closed field, an algebra of dimension $r$ that is a limit of copies of the split algebra has multiplication of asymptotic rank $r$, which is the least possible.

For coefficient arrays, the starting point is polynomial identity testing. Chukhin, Gajulapalli, Golovnev and Mihajlin \cite{CGGM26} use a contraction of integer coefficient arrays to obtain a deterministic identity test for syntactically set-multilinear integer circuits of size $s$ and degree $d$ in $t$ variables, with running time $s^{O(1)}t^{5d/6}$. From it they derive an unconditional alternative: either $\NE$ contains a language that requires Boolean circuits of size $2^{n}/(2n)$, or the constant-free classes $\VP^{0}$ and $\VNP^{0}$ over the integers are different. They also show that a test over a fixed finite field $\F$ with running time $s^{o(d)}t^{(1-\varepsilon)d}$ for infinitely many degrees $d$, even a nondeterministic one, would give the same alternative with $\VP_{\F}\neq\VNP_{\F}$ as its arithmetic branch. Three recent manuscripts give fast algorithms for contracting tensor networks \cite{Claude26,OpenAI26,WW26}. For counting, the algorithms for orthogonal vectors \cite{CW16,AC19} supply techniques that apply to pairs of half inputs. The passage from fast algorithms to lower bounds goes back to Williams \cite{Wil13}, and its form for sparse symmetric gates is due to Vyas and Williams \cite{VW23}.

\subsection{Our contributions}

\paragraph{Tensor rank over rings.} We work with two quantities. The first is the asymptotic rank $\tR_A(T)$ of a tensor $T$ over a ring $A$. The second is the relative cost $\rho_A(T\mid Q)$, the rate at which the number of copies of $Q^{\otimes n}$ needed to produce $T^{\otimes n}$ grows; the source $Q$ may itself have coefficients that are not units. We prove that both are unchanged under pure extensions of the ring, which include all faithfully flat extensions (\cref{src:2.4}). The proof groups the products of the entries of a fixed decomposition by multiplicity. At a cost polynomial in the power, the search for a decomposition over the smaller ring becomes a finite linear system, and purity is the condition under which linear systems descend.

We then describe what the ring contributes to the asymptotic spectrum. Every spectral character over $A$ induces a bounded multiplicative non-archimedean seminorm on $A$, and every such seminorm arises in this way (\cref{src:2.8,src:2.9}). The space of these seminorms is the Berkovich spectrum of $A$ with its trivial norm \cite{Ber90}, so the asymptotic spectrum of tensors over $A$ maps onto an analytic space attached to $A$, and not only onto its set of prime ideals. The seminorms with values in $\{0,1\}$ correspond to the characters that come from residue fields of $A$ (\cref{src:2.10}). The other seminorms carry information that no field sees, and over a discrete valuation ring this information can be computed: \cref{src:2.11} is an exact formula for the relative cost of two weighted diagonal tensors, and the example above is \cref{src:2.12}. For matrices the picture is complete. The spectrum of matrices over $A$ is homeomorphic to this Berkovich spectrum, and the relative cost of two matrices over an arbitrary ring is given by a formula in the values of their minors (\cref{src:14.1:cor3}). In general, each character extends to the valuation ring of its seminorm, and asymptotic rank over $A$ is the maximum of the asymptotic ranks over these valuation rings (\cref{src:14.1:thm1,src:14.1:cor2}).

Next we ask when rank bounds over fields give rank bounds over the ring. Asymptotic rank is local and does not see nilpotent elements, and for a ring that contains a field, or in which a positive integer is zero, it is the largest asymptotic rank over a residue field (\cref{src:3.1,src:3.2,src:3.3}). In mixed characteristic we give two tools. Denominators whose exponent is sublinear in the power can be removed (\cref{src:3.5}), and a geometric condition on a parameterization over $\Z$ bounds all integer denominators by one fixed integer (\cref{src:3.9}). With these we show that the asymptotic rank of a matrix over any commutative ring is its largest rank over a residue field (\cref{src:3.11}), that the same holds for tensors of format $2\times m\times n$ with flattening ranks (\cref{src:3.12}), that border rank at most three over all geometric fibers gives asymptotic rank at most three in every format (\cref{src:14.3:thm1}), and that every $3\times3\times3$ tensor over every ring has asymptotic rank at most five (\cref{src:14.6:thm1}).

For the multiplication of a commutative algebra that is free of rank $r$ over a ring, the asymptotic rank is at least $r$. We prove that it equals $r$, over an arbitrary base ring, when the geometric fibers are smoothable and $r\le 10$ (\cref{src:4.3}); the hypothesis on the fibers is automatic for $r\le 7$. The case $r=10$ needs an integer certificate, valid in every characteristic, that excludes one possible extra component of a fiber of the scheme of split laws (\cref{sec:src:B}). Without a bound on $r$ we prove the same equality when the fibers are generated by two elements (\cref{src:4.4}), when they are complete intersections (\cref{src:14.8:thm1}), and for several classes of local algebras with small powers of the radical (\cref{sec:src:14.9,sec:src:14.10}). Finally we treat local algebras whose radical is large. For Hilbert function $(1,e,\binom{e+1}{2},g)$ with $e\ge 5$, every algebra is smoothable when $g\le 3$ or $g\ge\binom{e+2}{3}-e-3$, and for no other value of $g$, in characteristic zero, in every characteristic up to $89$, and outside a fixed finite set of primes (\cref{src:15.5}). Between these two ranges the generic algebra is not smoothable; this obstructs border rank and leaves the asymptotic rank open.

\paragraph{Integer coefficient arrays.} Over the integers a sum of squares vanishes only if every term does, so a polynomial is zero exactly when the sum of the squares of its coefficients is zero. We compute this sum for a circuit by splitting the degree into many small pieces and contracting the resulting tensor networks with the algorithms of \cite{Claude26,OpenAI26,WW26}. The result is a deterministic identity test for integer circuits of size $S$ and degree $d$ in $t$ variables, with coefficients of at most $L$ bits, in time
\[
(S+d+L+\log(2t))^{O(d^{1/4})}\,2^{O\left(d\log(2t)/\sqrt{\log(2d)}\right)}
\]
(\cref{src:5.9}), where listing the monomials costs $2^{\Theta(d\log t)}$. For set-multilinear circuits on $d$ groups of $m$ variables the test runs in time $m^{\varepsilon d}$ times a polynomial, for every fixed $\varepsilon>0$ (\cref{src:5.17}). The same method computes the exact sum, over all positions, of the product of the entries of a fixed number of coefficient arrays (\cref{src:5.15}). Moments of order at most four are enough to verify that a supplied array is the entrywise product of two others, with no circuit for the product, and this verifies a Boolean circuit gate by gate (\cref{src:5.18}). The running times depend on the three imported contraction theorems, which we state as \cref{src:5.2,src:5.3,src:5.4} and do not reprove. An elementary algorithm with a weaker saving does not use them (\cref{src:5.16}). With moments of growing order we count the nonzero entries of an implicit table that takes few values, without knowing the values in advance (\cref{src:13.3}).

For Boolean circuits we count on the original input bits. Given polynomially many bilinear conditions over $\F_2$ on the two halves of an $n$-bit input, of polynomial total width and with no independence assumed, we compute the exact number of common solutions in time $2^{n-\Omega(n/\log n)}$ (\cref{src:6.2}). One product of thin rectangular matrices gives the counts for all pairs of buckets and all marginals at once (\cref{src:6.3}).

\paragraph{Finite characteristic.} Over a finite field there is no positivity, and we show that no short list of polynomial tests of low degree replaces it (\cref{src:7.1}). There is also more to ask for: when an integer array vanishes modulo $M$, we want a circuit for its quotient by $M$. For a circuit whose coefficients, followed gate by gate modulo $M$, form a graph of small treewidth, a dynamic program counts the nonzero residues and builds circuits for the remainder and the exact quotient, without factoring $M$ (\cref{src:7.2}). The main object of this part is a sum of products of tables in which different products factor along different partitions of the coordinates. No flattening keeps all terms of such a sum small. We give a deterministic test, over every field, whose cost is the size of the largest factor table times a factor that depends only on the number of terms and of coordinate groups; it returns a nonzero coefficient when it rejects and builds the quotient by a prime over the integers (\cref{src:8.1}). This settles a configuration of eight groups and three cuts at the vertices of a cube in $\poly(T)\,m^{4}$ operations. Counting distinct factor tables in place of terms improves the dependence on the number of partitions (\cref{src:9.1}), and the division extends to composite moduli (\cref{src:9.4,src:11.4:thm1}).

When the number $d$ of groups grows with the number $N$ of terms, the target is a test in time $(N+2)^{o(d)}\poly(d,\log(2m))\,m^{(1-\epsilon)d}$ (\cref{src:10.1}). We reach it in several regimes: with reusable advice of length polynomial in $N$, which can be generated uniformly in time exponential in a power of $N$ (\cref{src:10.1:thm1}); for few terms; for small alphabets; and under conditions on the scopes of the factors (\cref{sec:src:10.4,sec:src:10.5,sec:src:10.6,sec:src:10.7}). The unrestricted problem remains open. We reduce it to the construction, in polynomial time, of a universal family of rank-one probes over a binary alphabet at logarithmic degree (\cref{src:10.2:thm1}). We also prove limits: several natural encodings cannot give the test (\cref{sec:src:11.6,sec:src:11.7,sec:src:11.8}). A different algorithm tests polynomials of the form $P(g_1,\dots,g_v)$ by following Hasse derivatives through the states that are reached (\cref{src:12.2}).

\paragraph{Lower bounds.} If the accepting computations of a language that the nondeterministic time hierarchy \cite{Zak83} protects always had short algebraic descriptions that can be checked quickly, a machine could guess the description and decide the language too fast. With an encoding of computations whose table is longer than the running time by a polylogarithmic factor only (\cref{src:16.4}), and with the verifiers of the earlier parts, this gives unconditional lower bounds for restricted models. For an explicit family of tables $D_n$, every syntactically multilinear integer circuit of size $s$, depth $\Delta$ and scalar height $b$ satisfies $(b+1)(\Delta+1)s^{2}>2^{(\sigma-\epsilon)n}$ for infinitely many $n$, where $\sigma=(4-\omega)/6$ (\cref{src:16.11}). For polynomials of fixed degree $d$ on an alphabet of size $m$, every integer circuit, with no restriction on its topology, satisfies $9^{d}(b+1)s^{3}>m^{(\sigma-\epsilon)d}$ infinitely often (\cref{src:16.12}). The bounds charge the size of a circuit together with the height of its scalars. They extend to rational scalars through a certificate of degree four (\cref{src:17.5}) and to real and complex scalars with the cost charged to magnitude (\cref{src:18.2}).

For a fixed family such as the permanent the consequences are alternatives. Relative to the moment algorithm of \cref{src:5.17}, either $\NEXP\not\subseteq\Ppoly$, or a resource measure of rational circuits for the permanent exceeds $2^{m^{\delta}}$ for infinitely many $m$ and a fixed $\delta>0$ (\cref{src:19.2}). From the Boolean counting algorithm we obtain, for every fixed $k$, a language in $\QuasiNP$ without circuits of size $O(n^{(\log n)^{k}})$ of the form: one exact majority gate applied to parities of products $A_j(x)D_j(y)$ of arbitrary circuits on the two halves of a fixed split of the input (\cref{src:21:thm1}). We show that completing a partially specified matrix at rank two is $\NEXP$-complete in a succinct format (\cref{src:20.1:thm1}). The unrestricted identity test over a fixed finite field remains open, and \cref{sec:src:21.10} states what is missing. The alternative that this test was meant to yield has in the meantime been decided by its arithmetic branch, as explained above.

\paragraph{Where to start reading.} The paper has many results, and most readers will want a few of them. \Cref{tab:S01:guide} lists the ones we regard as the main results. In the body each of them is set in a shaded box with a star in the margin. Among these, the statements that we expect to be of widest interest are \cref{src:2.4}, the pair \cref{src:2.9,src:2.11} with \cref{src:2.12}, \cref{src:15.5}, \cref{src:5.9}, \cref{src:8.1}, and \cref{src:16.12}.

{\small
\begin{longtable}{@{}>{\raggedright\arraybackslash}p{0.2\textwidth}>{\raggedright\arraybackslash}p{0.76\textwidth}@{}}
\caption{The main results.}\label{tab:S01:guide}\\
\toprule
Result & What it says\\
\midrule
\endfirsthead
\toprule
Result & What it says\\
\midrule
\endhead
\bottomrule
\endfoot
\multicolumn{2}{@{}l}{Tensor rank over rings}\\
\midrule
\cref{src:2.4} & Asymptotic rank and relative cost do not change under pure ring extensions.\\
\cref{src:2.9} & Every bounded multiplicative seminorm of the ring, that is, every point of its Berkovich spectrum for the trivial norm, comes from a spectral character.\\
\cref{src:2.11} & Exact relative cost of weighted diagonal tensors over a discrete valuation ring; \cref{src:2.12} is the example in which no field detects the cost.\\
\cref{src:14.1:cor3} & For matrices, the asymptotic spectrum is homeomorphic to this Berkovich spectrum, with a formula for the relative cost over any ring.\\
\cref{src:3.3} & Over a ring that contains a field or has finite characteristic, asymptotic rank is the largest asymptotic rank over a residue field.\\
\cref{src:14.3:thm1} & Border rank at most three on all geometric fibers gives asymptotic rank at most three, in every format.\\
\cref{src:4.3} & Multiplication in a free algebra of rank $r\le10$ with smoothable fibers has asymptotic rank $r$ over any ring.\\
\cref{src:14.8:thm1} & The same for complete intersection fibers of any rank.\\
\cref{src:15.5} & The Hilbert functions $(1,e,\binom{e+1}{2},g)$, $e\ge5$, that contain only smoothable algebras.\\
\midrule
\multicolumn{2}{@{}l}{Integer coefficient arrays}\\
\midrule
\cref{src:5.9} & Deterministic identity test for integer circuits with exponent $o(d\log t)$.\\
\cref{src:5.15} & Exact mixed moments of a fixed number of coefficient arrays.\\
\cref{src:6.2} & Exact joint count of bilinear conditions over $\F_2$ on the original input bits in time $2^{n-\Omega(n/\log n)}$.\\
\midrule
\multicolumn{2}{@{}l}{Finite characteristic}\\
\midrule
\cref{src:7.2} & Counting nonzero residues and building the exact quotient by a modulus at small treewidth of the coefficient states.\\
\cref{src:8.1} & Zero test with witness, over every field, for sums of products along incompatible partitions, at the cost of the largest factor table.\\
\cref{src:10.1:thm1} & The same in growing degree, with a fixed saving in the exponent and reusable advice.\\
\cref{src:10.2:thm1} & Reduction of the unrestricted test in growing degree to a generator problem.\\
\cref{src:11.4:thm1} & Circuits for the residue and the exact quotient modulo any integer, under bounded overlap.\\
\cref{src:12.2} & Zero test and quotient for $P(g_1,\dots,g_v)$ through reachable Hasse states.\\
\midrule
\multicolumn{2}{@{}l}{Lower bounds}\\
\midrule
\cref{src:16.11} & Size and height lower bound for syntactically multilinear integer circuits.\\
\cref{src:16.12} & Size and height lower bound for integer circuits of fixed degree, with no restriction on topology.\\
\cref{src:19.2} & $\NEXP\not\subseteq\Ppoly$, or the permanent needs stretched exponential rational resources.\\
\cref{src:21:thm1} & $\QuasiNP$ has no quasipolynomial circuits consisting of an exact majority of parities of products on a fixed split.\\
\end{longtable}
}

Three kinds of statement in this paper should be kept apart. The results of Part~I and the lower bounds of \cref{sec:src:16,sec:src:17,sec:src:18,sec:src:21} are unconditional. The quantitative bounds of \cref{src:5.9,src:5.11,src:5.12,src:5.15,src:5.17}, and \cref{src:19.2}, rest on the imported contraction theorems. The statements about the unrestricted test over a fixed finite field are reductions or alternatives, and the test itself is open. No conclusion in this paper uses a separation of $\VP$ and $\VNP$.

The remainder of this paper is organized as follows. Part~I is on tensors over rings: \cref{sec:src:2} proves pure descent and describes the scalar values of spectral characters, \cref{sec:src:14.1} extends characters to valuation rings, \cref{sec:src:3,sec:src:14} pass from fields to rings for general tensors, and \cref{sec:src:4,sec:src:14.8,sec:src:15} treat the multiplication of algebras, with the computations for small length in \cref{sec:src:A,sec:src:B}. Part~II is on integer coefficient arrays: \cref{sec:src:5} gives the identity test and the moments, \cref{sec:src:13} counts with moments of growing order, and \cref{sec:src:6} counts on the original Boolean inputs. Part~III is on finite characteristic: \cref{sec:src:7} gives exact quotients, \cref{sec:src:8,sec:src:9} treat sums of products along incompatible partitions for a fixed number of groups, \cref{sec:src:10} lets the number of groups grow, \cref{sec:src:11} collects further certificates and limits, and \cref{sec:src:12} treats reachable states, profiles and repairs. Part~IV derives the lower bounds in \cref{sec:src:16,sec:src:17,sec:src:18,sec:src:19,sec:src:20,sec:src:21}. \Cref{sec:src:22} concludes, and \cref{sec:src:C} relates the paper to the companion proof record. The paper ends with a group of appendices that contain the complete proofs of the results proved only in outline in the main text: \cref{sec:app:PA,sec:app:PB,sec:app:PC,sec:app:PD,sec:app:PE} for \cref{sec:src:15}, \cref{sec:app:PF,sec:app:PG,sec:app:PH} for \cref{sec:src:10}, \cref{sec:app:PI} for the barriers to reencoding that \cref{sec:src:11} refers to, \cref{sec:app:PJ} for \cref{sec:src:13,sec:src:12}, and \cref{sec:app:PK,sec:app:PL,sec:app:PM} for the remarks of Part~IV on four partitions, magnitudes, slabs, packing, coherent proofs and bounded crossing cores.

\part{Tensor rank over rings}\label{part:I}
\section{Pure descent and the asymptotic spectrum over a ring}
\label{sec:src:2}

This section opens the first part of the paper, which studies tensor rank over a commutative ring $A$ that need not be a field.
Over fields, passing to a larger field does not change the rate at which the rank of the powers of a tensor grows.
Over a ring two things are different.
Firstly, it is not clear which ring extensions $A\subset B$ leave this rate unchanged.
Secondly, a tensor over $A$ can have coefficients that are neither zero nor invertible, and nothing over a field corresponds to such coefficients.
The section has one aim for each of these two points.

The first aim is a descent theorem.
We show in \cref{src:2.4} that the rate is the same over $A$ and over $B$ whenever the extension $A\subset B$ is pure, a condition that holds for all faithfully flat extensions.
The theorem covers more than rank.
The rank of a tensor $T$ counts the copies of the unit tensor that are needed to produce $T$.
Over a ring one also wants to count the copies of a second tensor $Q$, which we call the source and which may itself have nonunit coefficients.
We define this relative cost in \cref{sec:src:2.1} and show that it descends along pure extensions as well.

The second aim is to find what the ring $A$ contributes to the comparison of tensors beyond what is visible over the fields to which $A$ maps.
Our tool is the asymptotic spectrum of Strassen, in the form given by Wigderson and Zuiddam \cite{WZ26}.
It describes the asymptotic comparison of tensors by a family of functions with real values, which we call spectral characters.
We show three things about them.
Firstly, every spectral character over $A$ defines a bounded multiplicative non-archimedean seminorm on the ring $A$; this is \cref{src:2.8}.
Secondly, every such seminorm comes from a character, by \cref{src:2.9}.
Thirdly, the seminorms that take only the values $0$ and $1$ belong to the characters that come from residue fields of $A$, by \cref{src:2.10}.
The remaining seminorms belong to characters that do not come from any field, and such characters can decide a comparison of two tensors.

\Cref{src:2.12} is the example to keep in mind.
Let $V$ be a discrete valuation ring with uniformizer $\pi$, and put $T=\diag(1,\pi)$ and $Q=\diag(1,\pi^2)$.
Over the fraction field of $V$ and over its residue field the two tensors are equivalent.
Over $V$ itself, producing the $n$th power of $T$ takes at least $\bigl((1+\sqrt2)/2\bigr)^n$ copies of the $n$th power of $Q$.
The section ends with \cref{src:2.13}, a formula for the asymptotic rank over a discrete valuation ring in terms of the fraction field and of ranks modulo powers of $\pi$.

The only results we import are two theorems of \cite{WZ26}, stated below as \cref{src:2.1,src:2.2}.
The study of characters and seminorms continues in \cref{sec:src:14.1}, where each character is extended to a valuation ring determined by its seminorm.

\subsection{Tensors, relative cost and spectral characters}
\label{sec:src:2.1}

We fix a nonzero commutative ring $A$ with unit and an integer $m\ge2$, the order of our tensors.
This subsection sets up the vocabulary for the whole first part of the paper.
It recalls tensors, their rank and the relation of restriction, it defines the cost of a target tensor relative to a source tensor, and it introduces the semiring of positive tensors together with its spectral characters.
Over a field all of it is standard.
We go through it with some care because a few points change over a ring, and the notion of a positive tensor exists only because of them.

\subsubsection{Tensors, rank and restriction}

A tensor over $A$ is an element $T$ of a tensor product $M_1\otimes_A\dots\otimes_A M_m$ of finite free $A$-modules.
The modules $M_j$ are the legs of $T$, and the list $(d_1,\dots,d_m)$ of their ranks is the format of $T$.
After a choice of bases, $T$ is an array of elements $T_{i_1\dots i_m}$ of $A$ with $1\le i_j\le d_j$, and we pass freely between the two descriptions.
We also say finite tensor when we want to stress that the tensor is arbitrary and, in particular, need not be positive in the sense defined below.
For $m=2$ a tensor is a matrix.
For $m=3$ it encodes a bilinear map, for example the multiplication of an algebra that is finite free over $A$.
Such multiplication tensors are studied in \cref{sec:src:4}.

A pure tensor is one of the form $v_1\otimes\dots\otimes v_m$ with $v_j\in M_j$.
The rank $R_A(T)$ is the smallest number $r$ such that $T$ is a sum of $r$ pure tensors, and the zero tensor has rank zero.
Every tensor is the sum of its coordinate tensors $T_{i_1\dots i_m}\,e_{i_1}\otimes\dots\otimes e_{i_m}$, where the $e_i$ are the basis vectors of the legs, and each coordinate tensor is pure.
So $R_A(T)\le d_1\cdots d_m$.
We call this way of writing a tensor its coordinate expansion.
The rank depends on the ring.
If $A\to B$ is a ring map, we write $T_B$ for the tensor over $B$ given by the same array read in $B$, and we call it the base change of $T$.
A decomposition over $A$ gives one over $B$, so $R_B(T_B)\le R_A(T)$.
There is no reason for equality, because $B$ offers more vectors $v_j$ to choose from.

Tensors of the same order can be multiplied leg by leg.
If $T$ has legs $M_j$ and $U$ has legs $N_j$, then $T\otimes U$ is regarded as a tensor of order $m$ again, with legs $M_j\otimes_A N_j$.
In coordinates its entries are the products $T_{i_1\dots i_m}U_{i'_1\dots i'_m}$, and the index on the $j$th leg is the pair $(i_j,i'_j)$.
For matrices this is the Kronecker product.
We write $T^{\otimes n}$ for the product of $n$ copies of $T$ and call it the $n$th legwise power of $T$: the corresponding legs of the $n$ copies are combined.
The product of two pure tensors is pure, so rank is submultiplicative, $R_A(T\otimes U)\le R_A(T)\,R_A(U)$.

The quantity we study is the rate at which $R_A(T^{\otimes n})$ grows with $n$.
To define it we set aside one case that does not occur over a field.
We call $T$ tensor-nilpotent if $T^{\otimes n}=0$ for some $n$, which can happen when $A$ has nilpotent elements.
Then all larger powers vanish as well, and the rate is zero.
If $T$ is not tensor-nilpotent, every $R_A(T^{\otimes n})$ is at least one, the sequence $\log R_A(T^{\otimes n})$ is subadditive, and Fekete's lemma shows that the limit below exists and equals the infimum.
In both cases
\[
  \tR_A(T)=\lim_{n\to\infty}R_A(T^{\otimes n})^{1/n}=\inf_{n\ge1}R_A(T^{\otimes n})^{1/n}.
\]
We call $\tR_A(T)$ the asymptotic rank of $T$ over $A$.
All results of this section concern the asymptotic rank and its relative version defined below.
None of them bounds the rank of a single tensor.

The following constructions are used all the time.
The direct sum $T\oplus U$ of two tensors has legs $M_j\oplus N_j$ and is the block diagonal array with blocks $T$ and $U$, all entries outside the two blocks being zero.
For an integer $r\ge1$ we write $rQ$ for the direct sum of $r$ copies of $Q$.
This is not the scalar multiple of $Q$ by $r$.
The scalar tensor $[a]$, for $a\in A$, has format $(1,\dots,1)$ and its single entry is $a$.
We write $\one=[1]$ for the scalar tensor with entry one.
The diagonal tensor with entries $u_1,\dots,u_s\in A$ is
\[
  \diag(u_1,\dots,u_s)=\sum_{i=1}^{s}u_i\,e_i^{\otimes m}=[u_1]\oplus\dots\oplus[u_s].
\]
In particular $r\one=\diag(1,\dots,1)$ is the diagonal tensor with $r$ entries equal to one.
The legwise product distributes over direct sums, and $[a]\otimes T$ is the scalar multiple $aT$.
As an example of a power, $\diag(u_1,u_2)^{\otimes n}$ is the diagonal tensor with $2^n$ entries, in which the product $u_1^{\,n-s}u_2^{\,s}$ occurs $\binom ns$ times for each $s$.

The basic relation between tensors is restriction.
It expresses that one tensor can be produced from another by linear maps on the legs, so that every decomposition of the second tensor gives a decomposition of the first with the same number of terms.

\begin{definition}\label{src:2.1:def1}
Let $T$ and $Q$ be tensors of the same order over $A$, with possibly different leg dimensions.
We say that $T$ is a restriction of $Q$, or that $Q$ restricts to $T$, and we write $T\preceq_A Q$, if separate $A$-linear maps on the legs of $Q$ send it to $T$.
That is, if $Q$ has legs $N_j$ and $T$ has legs $M_j$, there are $A$-linear maps $L_j\colon N_j\to M_j$ with $(L_1\otimes\dots\otimes L_m)Q=T$.
We call the $L_j$ leg maps.
A tensor $Q$ is positive if $\one\preceq_A Q$.
\end{definition}

Restriction is reflexive and transitive, so it is a preorder on the tensors of order $m$.
It is preserved by base change, since leg maps can be base changed.
Rank is a special case of it.
The images of the diagonal tensor $r\one=\sum_{i=1}^r e_i^{\otimes m}$ under leg maps are the sums $\sum_{i=1}^{r}L_1(e_i)\otimes\dots\otimes L_m(e_i)$, and the vectors $L_j(e_i)$ can be prescribed freely.
Hence, for every tensor $T$ and every integer $r\ge1$,
\begin{equation}\label{eq:S02:rank-unit}
  R_A(T)\le r\quad\Longleftrightarrow\quad T\preceq_A r\one .
\end{equation}

Two operations change a tensor in an inessential way.
One is a change of basis in a leg.
The other is zero padding, which enlarges a leg by a free summand on which all entries of the tensor are zero.
We regard tensors up to these two operations.
A tensor and its modification are restrictions of each other, and we call two tensors with this property equivalent.
Rank, and every quantity defined below from the preorder, is the same for equivalent tensors, so the identification does not affect any calculation.

Positivity is the one notion here that is special to rings.
Over a field every nonzero tensor $Q$ is positive: project each leg onto a coordinate at which $Q$ has a nonzero entry, and divide by that entry.
Over a ring this fails.
The scalar tensor $[a]$ restricts to $\one$ if and only if $x_1\cdots x_m\,a=1$ for some $x_j\in A$, so $[a]$ is positive if and only if $a$ is a unit.
The theory of asymptotic spectra needs every tensor under consideration to dominate $\one$, and this is why we single out the positive tensors.
Positivity survives direct sum, tensor product and base change.
Indeed, if $\one\preceq_A Q$ then $\one\preceq_A Q\oplus Q'$ for every $Q'$, by projecting onto the first block.
If also $\one\preceq_A Q'$, then $\one=\one\otimes\one\preceq_A Q\otimes Q'$.
Leg maps that send $Q$ to $\one$ over $A$ still do so after base change.

\subsubsection{The cost of a target relative to a source}

By \eqref{eq:S02:rank-unit} the rank of $T$ is the least number of copies of $\one$ that restrict to $T$.
We now replace $\one$ by an arbitrary positive tensor $Q$.
Over a ring this is needed because the tensors one wants to start from can have nonunit coefficients.
Comparing $T$ and $Q$ with $\one$ separately then loses the relation between them: in \cref{src:2.12} both tensors have asymptotic rank two, and the cost of producing one from the other is larger than one.

\begin{definition}\label{src:2.1:def2}
Let $Q$ be a positive tensor over $A$ and let $T$ be any tensor of the same order.
We call $Q$ the source and $T$ the target.
For $n\ge1$ the copy cost of $T^{\otimes n}$ is the least number of copies of $Q^{\otimes n}$ that restrict to $T^{\otimes n}$, and the relative cost of $T$ with respect to $Q$ is its rate of growth:
\begin{equation}\label{eq:src:2.1}
  c_A(n;T\mid Q)=\min\{r\in\N_{\ge1}:T^{\otimes n}\preceq_A rQ^{\otimes n}\},
  \qquad
  \rho_A(T\mid Q)=\lim_{n\to\infty}c_A(n;T\mid Q)^{1/n}.
\end{equation}
\end{definition}

Both quantities are well defined.
The copy cost is finite by coordinate expansion and positivity.
In detail, $T^{\otimes n}\preceq_A r\one$ when $r$ is the number of coordinates of $T^{\otimes n}$, and $r\one\preceq_A rQ^{\otimes n}$ because $Q^{\otimes n}$ is positive.
The copy cost is also submultiplicative in $n$.
From $T^{\otimes n}\preceq_A rQ^{\otimes n}$ and $T^{\otimes n'}\preceq_A r'Q^{\otimes n'}$ we get $T^{\otimes(n+n')}\preceq_A rr'\,Q^{\otimes(n+n')}$ by multiplying the two restrictions.
Since $c_A(n;T\mid Q)\ge1$, Fekete's lemma applies to the logarithms.
The limit in \eqref{eq:src:2.1} therefore exists and equals $\inf_{n}c_A(n;T\mid Q)^{1/n}$.

Two conventions are built into \eqref{eq:src:2.1}.
Firstly, the same power $n$ stands on both sides.
The relative cost measures how many copies of the source are needed, and it does not trade powers of the source against powers of the target.
Secondly, the number of copies is at least one, even when $T^{\otimes n}$ is zero.
We keep this convention of positive copies throughout, and it gives $\rho_A(T\mid Q)\ge1$ in all cases.
For the source $Q=\one$ the equivalence \eqref{eq:S02:rank-unit} shows that $c_A(n;T\mid\one)=\max\{1,R_A(T^{\otimes n})\}$.
So for a target that is not tensor-nilpotent, $\rho_A(T\mid\one)=\tR_A(T)$.
For a tensor-nilpotent target the relative cost equals one while the asymptotic rank equals zero.
One could alternatively permit zero copies.
All comparisons through the spectrum in this section have positive targets, for which the two choices agree, so the convention does not affect them.

\subsubsection{The semiring of positive tensors and its spectrum}

The theory of asymptotic spectra starts from a commutative semiring with a preorder and studies it through its monotone homomorphisms to the real numbers.
In our case the semiring consists of the positive tensors, the preorder is restriction, and the homomorphisms are the spectral characters defined below.
The theory places conditions on the preorder, which we check in \cref{src:2.1:lem1}.
Its two theorems that we need are stated as \cref{src:2.1,src:2.2} and used without proof.
From them we derive \cref{src:2.3}, a formula for the relative cost in terms of characters, on which all later computations rest.

\begin{definition}\label{src:2.1:def3}
We write $\mathcal S(A)$ for the set of positive tensors of order $m$ over $A$, taken up to the identifications made above.
With direct sum as addition and legwise tensor product as multiplication it is a commutative semiring, and its multiplicative identity is $\one$.
The zero tensor is not positive, and we do not add it to this semiring.
For $T,Q\in\mathcal S(A)$ we define asymptotic restriction by
\[
  T\preceq_{\mathrm{as},A}Q\quad\Longleftrightarrow\quad\rho_A(T\mid Q)\le1 .
\]
\end{definition}

Equivalently, $T\preceq_{\mathrm{as},A}Q$ holds if and only if there are positive integers $u_n$ with $u_n^{1/n}\to1$ such that $T^{\otimes n}\preceq_A u_nQ^{\otimes n}$ for all $n$.
If $\rho_A(T\mid Q)\le1$ one takes $u_n=c_A(n;T\mid Q)$, whose $n$th roots are at least one and converge to $\rho_A(T\mid Q)$.
Conversely such integers satisfy $c_A(n;T\mid Q)\le u_n$.
So asymptotic restriction allows a number of copies of the source that grows more slowly than $c^n$ for every $c>1$.
The positive integers sit in $\mathcal S(A)$ as the diagonal tensors $r\one$.

The theory places three conditions on a preordered semiring.
The preorder is compatible with the two operations, it induces the usual order on the natural numbers, and every element is at most $r$ times any other element for some natural number $r$.
The last two are the embedding of the natural numbers and the strong Archimedean property of \cite[Definition~2.4]{WZ26}, and a preorder with these properties is called a Strassen preorder there.

\begin{lemma}\label{src:2.1:lem1}
The restriction preorder on $\mathcal S(A)$ has the following properties.
\begin{enumerate}[label=(\roman*)]
\item Restriction is compatible with both semiring operations: if $T\preceq_A Q$ and $T'\preceq_A Q'$, then $T\oplus T'\preceq_A Q\oplus Q'$ and $T\otimes T'\preceq_A Q\otimes Q'$.
Moreover a summand restricts from a direct sum, $T\preceq_A T\oplus T'$.
\item For positive integers $r,s$ we have $r\one\preceq_A s\one$ if and only if $r\le s$.
\item A positive tensor $T$ is at least $\one$ and at most some diagonal tensor: $\one\preceq_A T\preceq_A r\one$ for some positive integer $r$.
\end{enumerate}
Thus the embedding of the natural numbers and the strong Archimedean property of \cite[Definition~2.4]{WZ26} hold, and $\preceq_A$ is a Strassen preorder on $\mathcal S(A)$.
\end{lemma}

\begin{proof}
For (i), the direct sums of the leg maps witness the first relation and their Kronecker products witness the second.
The summand $T$ is the image of $T\oplus T'$ under the projections of the legs onto the first block.

For (iii), the relation $\one\preceq_A T$ is the definition of positivity, and $T\preceq_A r\one$ holds by coordinate expansion and \eqref{eq:S02:rank-unit}, with $r$ the number of coordinates of $T$.

For (ii), if $r\le s$ then $r\one$ is the image of $s\one$ under the projections onto the first $r$ coordinates of each leg.
For the forward implication we pass to a residue field.
The ring $A$ is nonzero, so it has a maximal ideal $\mathfrak m$, and a restriction $r\one\preceq_A s\one$ gives a restriction over the field $A/\mathfrak m$ by base change.
Since $m\ge2$ we can split the legs into two nonempty groups and regard both tensors as matrices.
The diagonal tensor $r\one$ then becomes a matrix with $r$ entries equal to one, in distinct rows and distinct columns, and zeros elsewhere.
Its rank is $r$.
The leg maps become one matrix acting on the rows and one acting on the columns, and the rank of a product of matrices over a field is at most the rank of each factor.
Hence $r\le s$.

The last sentence of the lemma follows.
Property (ii) is the embedding of the natural numbers.
For the strong Archimedean property let $T,Q\in\mathcal S(A)$; then (iii) and (i) give $T\preceq_A r\one\preceq_A rQ$.
\end{proof}

Property (iii) is the reason for working in the semiring of positive tensors.
An arbitrary nonzero tensor over a ring need not dominate the unit.

\begin{definition}\label{src:2.1:def4}
A spectral character of $\mathcal S(A)$ is a map $\lambda\colon\mathcal S(A)\to\R_{\ge1}$ that is monotone under restriction, so that $T\preceq_A Q$ implies $\lambda(T)\le\lambda(Q)$, and that satisfies
\[
  \lambda(\one)=1,\qquad\lambda(T\oplus Q)=\lambda(T)+\lambda(Q),\qquad\lambda(T\otimes Q)=\lambda(T)\lambda(Q).
\]
We denote the set of spectral characters by $\Delta(A)$ and give it the topology of pointwise convergence.
\end{definition}

A spectral character measures the size of positive tensors by real numbers in a way that respects the preorder and both operations.
Its values are at least one because $\one\preceq_A T$ for every positive $T$.
By additivity $\lambda(r\one)=r$, and so \eqref{eq:S02:rank-unit} gives
\begin{equation}\label{eq:S02:char-rank}
  \lambda(T)\le R_A(T)\qquad\text{for all }\lambda\in\Delta(A)\text{ and }T\in\mathcal S(A).
\end{equation}
The simplest example of a spectral character comes from a field $F$ with a ring map $A\to F$.
Split the $m$ legs into two nonempty groups, regard the base change $T_F$ as a matrix, and take its rank.
\Cref{src:2.9} constructs a larger family of characters in the same way, with a valuation ring in place of the field.
The set $\Delta(A)$ is the asymptotic spectrum of the preordered semiring $\mathcal S(A)$.

The first imported theorem is the duality that makes characters useful.
The characters together decide asymptotic restriction, and the largest value that they take on a tensor is its asymptotic rank.

\begin{theorem}[{\cite[Theorems 3.22 and 3.25]{WZ26}}]\label{src:2.1}
On a semiring with Strassen preorder, asymptotic comparison is equivalent to pointwise comparison under every spectral character.
For positive tensors $T$ and $Q$ in the semiring $\mathcal S(A)$ above,
\[
  T\preceq_{\mathrm{as},A}Q\quad\Longleftrightarrow\quad\lambda(T)\le\lambda(Q)\ \text{ for every }\lambda\in\Delta(A),
  \qquad\qquad
  \tR_A(T)=\sup_{\lambda\in\Delta(A)}\lambda(T).
\]
\end{theorem}

The second imported theorem concerns a homomorphism $\varphi$ between two such semirings.
It is called an order embedding if $a\le b$ holds if and only if $\varphi(a)\le\varphi(b)$ holds.
A character of the target semiring restricts to a character of the source semiring by composition with $\varphi$, and the theorem says that every character of the source arises in this way.

\begin{theorem}[{\cite[Theorem 4.16]{WZ26}}]\label{src:2.2}
A semiring homomorphism that is an order embedding between semirings with Strassen preorders induces a surjection of spectra by restriction of characters.
\end{theorem}

We will apply \cref{src:2.2} to base change along a ring extension.
We do not claim that base change is an order embedding for restriction itself.
For pure extensions it is one for asymptotic restriction, as \cref{src:2.4} will show.
So we need to know that asymptotic restriction is again a Strassen preorder and that passing to it does not change the spectrum.

\begin{lemma}\label{src:2.1:lem2}
Asymptotic restriction $\preceq_{\mathrm{as},A}$ is a preorder on $\mathcal S(A)$ that is compatible with both semiring operations.
Its natural numbers and its strong Archimedean bounds are the same as those of $\preceq_A$, so it is a Strassen preorder.
The two preorders $\preceq_A$ and $\preceq_{\mathrm{as},A}$ have the same spectrum.
\end{lemma}

\begin{proof}
By \cref{src:2.1}, asymptotic restriction is described by inequalities under the characters: $T\preceq_{\mathrm{as},A}Q$ if and only if $\lambda(T)\le\lambda(Q)$ for all $\lambda\in\Delta(A)$.
A relation of this form is reflexive and transitive.
It is compatible with direct sum and legwise product because each $\lambda$ is additive and multiplicative with positive values.

If $T\preceq_A Q$ then $T\preceq_{\mathrm{as},A}Q$, with $u_n=1$ for all $n$.
So the bounds $\one\preceq T\preceq r\one$ of \cref{src:2.1:lem1} remain valid, and $r\le s$ implies $r\one\preceq_{\mathrm{as},A}s\one$.
Conversely, if $r\one\preceq_{\mathrm{as},A}s\one$ then $r^n\one\preceq_A u_ns^n\one$ with $u_n^{1/n}\to1$.
\Cref{src:2.1:lem1} gives $r^n\le u_ns^n$, and $r\le s$ follows by taking $n$th roots.

For the spectrum, let $\lambda\in\Delta(A)$ and suppose $T\preceq_{\mathrm{as},A}Q$.
Applying $\lambda$ to $T^{\otimes n}\preceq_A u_nQ^{\otimes n}$ gives $\lambda(T)^n\le u_n\lambda(Q)^n$, and taking $n$th roots gives $\lambda(T)\le\lambda(Q)$.
So a character that is monotone for restriction is also monotone for asymptotic restriction.
The converse is clear, because the second preorder contains the first.
\end{proof}

In what follows we use the extension theorem, \cref{src:2.2}, only for the asymptotic preorder.
This avoids any unsupported assertion about restriction itself.

The next proposition computes the relative cost from the characters.
The cost is the largest ratio $\lambda(T)/\lambda(Q)$, except that it is never smaller than one.
For $Q=\one$ it reduces to the formula for the asymptotic rank in \cref{src:2.1}.

\begin{proposition}\label{src:2.3}
For positive $T,Q$,
\begin{equation}\label{eq:src:2.2}
  \rho_A(T\mid Q)=\max\Bigl\{1,\ \sup_{\lambda\in\Delta(A)}\frac{\lambda(T)}{\lambda(Q)}\Bigr\}.
\end{equation}
\end{proposition}

\begin{proof}
Let $\lambda\in\Delta(A)$ and $n\ge1$, and put $r=c_A(n;T\mid Q)$, so that $T^{\otimes n}\preceq_A rQ^{\otimes n}$.
Monotonicity, additivity and multiplicativity give
\begin{equation}\label{eq:S02:char-lower}
  \lambda(T)^n\le c_A(n;T\mid Q)\,\lambda(Q)^n .
\end{equation}
Taking $n$th roots and letting $n$ grow gives $\lambda(T)/\lambda(Q)\le\rho_A(T\mid Q)$.
Also $\rho_A(T\mid Q)\ge1$ because at least one copy is always counted.
This is the lower bound in \eqref{eq:src:2.2}.

For the upper bound define
\[
  C=\max\Bigl\{1,\ \sup_{\lambda}\lambda(T)/\lambda(Q)\Bigr\}.
\]
It is finite because $\lambda(T)\le R_A(T)$ by \eqref{eq:S02:char-rank} and $\lambda(Q)\ge1$.
Fix an integer $k\ge1$.
All characters satisfy
\[
  \lambda(T^{\otimes k})=\lambda(T)^k\le C^k\lambda(Q)^k\le\lceil C^k\rceil\,\lambda(Q^{\otimes k})=\lambda\bigl(\lceil C^k\rceil Q^{\otimes k}\bigr).
\]
\Cref{src:2.1} implies $T^{\otimes k}\preceq_{\mathrm{as}}\lceil C^k\rceil Q^{\otimes k}$.
So there are positive integers $u_n$ with $u_n^{1/n}\to1$ and
\[
  T^{\otimes kn}\preceq_A u_n\bigl(\lceil C^k\rceil Q^{\otimes k}\bigr)^{\otimes n}=u_n\lceil C^k\rceil^{n}\,Q^{\otimes kn}.
\]
Thus for the powers $kn$ the copy cost is at most $\lceil C^k\rceil^{n}u_n$.
The limit that defines the rate can be computed along the multiples of $k$, and we get
\[
  \rho_A(T\mid Q)\le\lceil C^k\rceil^{1/k}.
\]
Since $C\ge1$ we have $\lceil C^k\rceil\le2C^k$, so the right side is at most $2^{1/k}C$.
Let $k\to\infty$.
\end{proof}

\begin{remark}\label{src:2.1:rem1}
The proof of \cref{src:2.3} never cancels an exponentially large number of copies in a direct sum.
The formula is a consequence of the duality of \cref{src:2.1} for equally many tensor powers of the source and of the target.
It does not concern the other convention for relative cost, in which different numbers of powers are compared and the ratio of the exponents is measured.
\end{remark}

\subsection{Pure descent}
\label{sec:src:2.2}

We come to the first aim of the section.
Let $A\subset B$ be an extension of rings.
Base change can only lower ranks and copy costs, and we ask when the asymptotic rank and the relative cost of tensors over $A$ are the same over $B$.
The condition we use is purity, which we recall now.

An injective ring map $A\to B$ is pure as a map of $A$-modules if $M\to M\otimes_AB$ is injective for every $A$-module $M$.
Faithfully flat extensions are pure, and a split $A$-module inclusion is pure, that is, an inclusion for which $A$ is a direct summand of $B$ as an $A$-module.
Equivalently for our purpose, purity is the following statement about linear equations.
Let $Cx=b$ be a finite linear system whose coefficient matrix $C$ and right side $b$ have entries in $A$.
If the system is soluble over $B$, then it is soluble over $A$.
We use only this consequence of purity, and it is seen as follows.
Let $M$ be the cokernel of the map of free $A$-modules given by $C$.
The system is soluble over $A$ if and only if the class of $b$ in $M$ is zero, and it is soluble over $B$ if and only if the image of this class in $M\otimes_AB$ is zero.
The class of $b$ maps to zero and hence is zero.

Purity is a linear condition.
It does not imply that arbitrary polynomial systems descend.
The statement that $T^{\otimes n}$ is a restriction of $rQ^{\otimes n}$ is a system of polynomial equations in the entries of the leg maps, and the statement that $T^{\otimes n}$ has rank at most $r$ is a polynomial system in the coordinates of the vectors of a decomposition.
So purity cannot be applied to a single power.
The next theorem says that the rates descend nevertheless.
Its proof reduces the nonlinear question, asymptotically, to a linear system of the kind above.

\begin{headline}
\begin{theorem}\label{src:2.4}
Let $A\subset B$ be a pure extension of nonzero commutative unital rings.
For each finite tensor $T$ over $A$,
\[
  \tR_A(T)=\tR_B(T_B).
\]
For every positive source $Q$ and finite target $T$ over $A$, also
\begin{equation}\label{eq:src:2.3}
  \rho_A(T\mid Q)=\rho_B(T_B\mid Q_B).
\end{equation}
Finite exact ranks or finite copy costs need not agree.
\end{theorem}
\end{headline}

The last sentence of the theorem is illustrated by the extension $\R\subset\C$, which is pure because it is an extension of fields.
The multiplication of $\C$, regarded as a bilinear map over $\R$, is a tensor of order three that has rank three over $\R$ and rank two over $\C$.

The proof rests on one observation about powers.
Take a vector $v=x_1e_1+\dots+x_be_b$ with coordinates $x_i$ in $B$.
Its $N$th tensor power has $b^N$ coordinates, and the coordinate at position $(i_1,\dots,i_N)$ is the monomial $x_{i_1}\cdots x_{i_N}$.
Only $\binom{N+b-1}{b-1}$ different monomials of degree $N$ exist, a number that is polynomial in $N$.
Collecting the positions that carry the same monomial gives
\[
  v^{\otimes N}=\sum_{\abs{\alpha}=N}x^{\alpha}\,\iota_\alpha ,
\]
where $\alpha$ runs over the exponent vectors of degree $N$ and $\iota_\alpha$ is the vector with entry $1$ at the positions whose monomial is $x^\alpha$ and entry $0$ elsewhere.
For $b=2$ and $N=2$ this reads
\[
  (x_1e_1+x_2e_2)^{\otimes2}=x_1^2\,e_1\otimes e_1+x_1x_2\,(e_1\otimes e_2+e_2\otimes e_1)+x_2^2\,e_2\otimes e_2 .
\]
The vectors $\iota_\alpha$ do not involve the $x_i$, which appear only as scalar weights.
The same holds for the entries of a matrix in place of the coordinates of a vector.
So when a restriction over $B$ of some power of $T$ is raised to a further power $N$, it can be rewritten as a linear combination, with weights in $B$, of tensors that are defined over $A$.
The number of these tensors exceeds the number of terms of the naive power by a factor that is only polynomial in $N$.
Finding weights is a linear problem, which purity moves from $B$ to $A$, and the polynomial factor disappears when roots are taken.

\begin{proof}[Proof of \cref{src:2.4}]
Base change gives one inequality.
A restriction over $A$ remains a restriction over $B$, and a decomposition into pure tensors remains one, so $c_B(n;T_B\mid Q_B)\le c_A(n;T\mid Q)$ and $R_B(T_B^{\otimes n})\le R_A(T^{\otimes n})$ for all $n$.
Hence $\rho_B(T_B\mid Q_B)\le\rho_A(T\mid Q)$ and $\tR_B(T_B)\le\tR_A(T)$.
We prove the reverse inequalities, beginning with the relative cost.

Fix any block length $k\ge1$ and a relative restriction $T_B^{\otimes k}\preceq_B qQ_B^{\otimes k}$.
Write it as a sum of $q$ images of $Q_B^{\otimes k}$ under legwise linear maps.
This is possible because the direct sum $qQ_B^{\otimes k}$ is the sum of its $q$ diagonal blocks, so a leg map on the direct sum is a collection of $q$ maps, one for each copy.
If $\Phi^{(c)}_j$ denotes the map on leg $j$ of the $c$th copy, the restriction reads
\begin{equation}\label{eq:S02:sum-of-images}
  T_B^{\otimes k}=\sum_{c=1}^{q}\bigl(\Phi^{(c)}_1\otimes\dots\otimes\Phi^{(c)}_m\bigr)Q_B^{\otimes k}.
\end{equation}
Taking the $N$th legwise power expands it as a sum of $q^N$ such images of $Q_B^{\otimes kN}$, one for each word $w=(w_1,\dots,w_N)$ of length $N$ in the $q$ choices:
\[
  T_B^{\otimes kN}=\sum_{w}\bigl(\Phi^{(w)}_1\otimes\dots\otimes\Phi^{(w)}_m\bigr)Q_B^{\otimes kN},
  \qquad
  \Phi^{(w)}_j=\Phi^{(w_1)}_j\otimes\dots\otimes\Phi^{(w_N)}_j .
\]

For each leg $j$, list the finitely many scalar entries in its original $q$ maps $\Phi^{(1)}_j,\dots,\Phi^{(q)}_j$, with distinct formal labels even when their values coincide.
A label consists of the copy $c$ and of the row and the column of the entry.
Call the list $\mathcal E_j$, of length $b_j$.
For an exponent vector $\alpha\in\N^{b_j}$ we write $\mathcal E_j^{\alpha}$ for the product of the entries of the list with multiplicities $\alpha$, an element of $B$.
For a fixed word $w$, every entry of its powered map $\Phi^{(w)}_j$ on leg $j$ is a product of $N$ entries of the list, one from each of the factors $\Phi^{(w_1)}_j,\dots,\Phi^{(w_N)}_j$.
It is therefore a monomial of degree $N$ in the entries of $\mathcal E_j$.
Group the entries by the exponent vector $\alpha$ of that monomial, and let $I^{(w)}_{j,\alpha}$ be the matrix with entry $1$ at the positions whose exponent vector is $\alpha$ and entry $0$ elsewhere.
Because the labels are distinct, each position has one exponent vector.
The map is therefore a sum
\[
  \Phi^{(w)}_j=\sum_{\abs{\alpha}=N}\mathcal E_j^{\alpha}\,I^{(w)}_{j,\alpha}
\]
of scalar weights times indicator matrices with entries $0$ and $1$, which are matrices over $A$.
There are at most $\binom{N+b_j-1}{b_j-1}$ such matrices, the number of exponent vectors of degree $N$ in $b_j$ variables.

Expanding over the $m$ legs, we obtain
\begin{equation}\label{eq:S02:grouped}
  T_B^{\otimes kN}=\sum_{w}\ \sum_{\alpha_1,\dots,\alpha_m}\Bigl(\prod_{j=1}^{m}\mathcal E_j^{\alpha_j}\Bigr)\,
  \bigl(I^{(w)}_{1,\alpha_1}\otimes\dots\otimes I^{(w)}_{m,\alpha_m}\bigr)Q^{\otimes kN}.
\end{equation}
So $T^{\otimes kN}$ is expressed over $B$ as a linear combination of at most
\begin{equation}\label{eq:src:2.4}
  q^N\prod_{j=1}^{m}\binom{N+b_j-1}{b_j-1}=q^N\,\poly_{k,q,\mathcal E}(N)
\end{equation}
tensors, each of them a restriction of $Q^{\otimes kN}$ by these indicator maps over $A$.

Equality of the finite coordinate arrays on the two sides of \eqref{eq:S02:grouped} gives a finite linear system for the scalar weights.
It has one unknown for each pair of a word $w$ and a tuple $(\alpha_1,\dots,\alpha_m)$, and one equation for each coordinate of the format of $T^{\otimes kN}$.
Its coefficient entries are the coordinates of the tensors $(I^{(w)}_{1,\alpha_1}\otimes\dots\otimes I^{(w)}_{m,\alpha_m})Q^{\otimes kN}$ and its right side consists of the coordinates of $T^{\otimes kN}$.
Both lie in $A$.
The solution displayed in \eqref{eq:S02:grouped}, namely the products $\prod_j\mathcal E_j^{\alpha_j}$, lies in $B$.
Purity supplies a solution in $A$.
Each new scalar weight can be absorbed into the first leg map of its summand.
We obtain $T^{\otimes kN}$ as a sum of images of $Q^{\otimes kN}$ under leg maps over $A$, one image for each unknown, and such a sum is a restriction of the corresponding number of copies of $Q^{\otimes kN}$.
So \eqref{eq:src:2.4} bounds the copy cost over $A$:
\[
  c_A(kN;T\mid Q)\le q^N\prod_{j=1}^{m}\binom{N+b_j-1}{b_j-1}.
\]

Take $kN$th roots as $N\to\infty$.
The polynomial factor disappears, because the block length $k$ and the initial lists $\mathcal E_j$ were fixed before $N$ was increased.
This gives $\rho_A(T\mid Q)\le q^{1/k}$.
We may take $q=c_B(k;T_B\mid Q_B)$, and then the infimum over $k$.
The result is $\rho_A(T\mid Q)\le\rho_B(T_B\mid Q_B)$, which proves \eqref{eq:src:2.3}.

For ordinary rank take a rank decomposition of a block $T_B^{\otimes k}$ into $q=R_B(T_B^{\otimes k})$ pure tensors and apply the same monomial grouping to the leg vectors.
The lists $\mathcal E_j$ now consist of the coordinates of the $q$ vectors on leg $j$, and the resulting summands are pure tensors $\iota^{(w)}_{1,\alpha_1}\otimes\dots\otimes\iota^{(w)}_{m,\alpha_m}$ of indicator vectors with entries $0$ and $1$.
The linear system for the weights again has coefficients and right side in $A$ and a solution in $B$, so it has a solution in $A$.
This gives $R_A(T^{\otimes kN})\le q^N\prod_j\binom{N+b_j-1}{b_j-1}$.
If a power has rank zero over $B$, then that power vanishes over $A$ because $A\to B$ is injective, and both asymptotic ranks are zero.
Otherwise $q\ge1$ for every $k$, and taking roots as before gives $\tR_A(T)\le R_B(T_B^{\otimes k})^{1/k}$ for every $k$, hence $\tR_A(T)\le\tR_B(T_B)$.
The argument thus proves equality of the ordinary asymptotic ranks, including the case in which they differ from the relative cost with source $\one$ because at least one copy is counted there.
No bound on the finite rank of $T$ itself has been asserted.
\end{proof}

Often an extension is known to be pure only in a weaker sense.
We say that $A\subset B$ is pure as an inclusion of abelian groups if $G\otimes_\Z A\to G\otimes_\Z B$ is injective for every abelian group $G$.
An extension that is pure as a map of $A$-modules has this property, as one sees by taking $M=G\otimes_\Z A$.
By the cokernel argument above, purity of abelian groups gives descent of solutions for linear systems $Cx=b$ in which the matrix $C$ has integer entries and $b$ has entries in $A$.
The next theorem observes that this is enough for ordinary rank, and for relative cost when the source is defined over the integers.
It is the form of descent used in \cref{sec:src:3} and in later sections.

\begin{theorem}\label{src:2.5}
If $A\subset B$ is pure only as an inclusion of abelian groups, ordinary asymptotic tensor rank is still preserved: $\tR_A(T)=\tR_B(T_B)$ for each finite tensor $T$ over $A$.
The same holds for relative copy cost with any fixed source defined over $\Z$ and restricting to $\one$ over $\Z$, read over $A$ and $B$.
That is, if $Q$ is a tensor over $\Z$ with $\one\preceq_\Z Q$, then $\rho_A(T\mid Q_A)=\rho_B(T_B\mid Q_B)$ for each finite tensor $T$ over $A$.
\end{theorem}

\begin{proof}
In the proof of \cref{src:2.4} for ordinary rank, each grouped pure indicator tensor has integer entries zero or one.
The linear system that determines the weights has integer coefficients, and its right side lies in $A$, so purity over $\Z$ is enough.
In the relative proof with an integral source, the grouped indicator maps applied to that source also have integer entries.
This again produces a finite linear system with integer coefficients.
Additive purity descends this system, and the rest of the proof is unchanged.

This reasoning would not justify relative descent with a varying source having arbitrary coefficients of $A$.
Those coefficients can appear in the linear system.
So the stronger hypothesis on the source is needed for this argument.
\end{proof}

The descent of the relative cost has a consequence for characters.
By \cref{src:2.4} a pure base change neither creates nor destroys asymptotic restrictions between tensors over $A$, and the extension theorem of the previous subsection then extends every character.

\begin{theorem}\label{src:2.6}
For a pure extension $A\subset B$, positive finite tensors over $A$ have the same asymptotic comparison after base change: $T\preceq_{\mathrm{as},A}Q$ if and only if $T_B\preceq_{\mathrm{as},B}Q_B$.
Every spectral character on $\mathcal S(A)$ extends to one on $\mathcal S(B)$:
\[
  \Delta(B)\longrightarrow\Delta(A)\quad\text{is surjective.}
\]
\end{theorem}

\begin{proof}
Base change $T\mapsto T_B$ maps $\mathcal S(A)$ to $\mathcal S(B)$ and preserves the semiring operations.
The equality \eqref{eq:src:2.3} makes it an order embedding for the asymptotic preorders, since $\rho_A(T\mid Q)\le1$ if and only if $\rho_B(T_B\mid Q_B)\le1$.
These are Strassen preorders with the same spectra as the original preorders, by \cref{src:2.1:lem2}.
Apply \cref{src:2.2} to that order embedding.
The map $\Delta(B)\to\Delta(A)$ is composition with base change, so its surjectivity says that every character on $\mathcal S(A)$ extends.
This is existence of an extension, not uniqueness, and it does not use an embedding for exact rank or for restriction.
\end{proof}

\begin{remark}\label{src:2.2:rem1}
Faithfully flat extensions and, when applicable, localization at primitive polynomial denominators are therefore useful ways to adjoin auxiliary elements, such as interpolation points, without changing the asymptotic comparisons of the original tensors.
Localization of a polynomial ring at its primitive polynomials is introduced in \cref{sec:src:3.2}.
The theorems of this subsection do not permit passing through arbitrary scalar inversions.
In particular the distinction in \cref{src:2.5} between constant integral sources and varying sources is essential.
\end{remark}

\subsection{Scalar values of spectral characters}
\label{sec:src:2.3}

We turn to the second aim of the section and ask what information a spectral character carries about the base ring itself.
The natural way to find out is to evaluate the character at the scalar tensors $[a]$, $a\in A$.
But the positive semiring contains no scalar tensor $[a]$ for a nonunit $a$, so these values must first be defined consistently.
The next lemma extends every character from positive tensors to all finite tensors, and shows that there is only one way to do it.
The device is to add a copy of $\one$, which makes any tensor positive, and to subtract its value again.

\begin{lemma}\label{src:2.7}
For $\lambda\in\Delta(A)$ and any finite tensor $U$, the formula
\[
  \widehat\lambda(U)=\lambda(\one\oplus U)-1
\]
gives the unique extension of $\lambda$ to all finite tensors that is nonnegative, additive for direct sum, multiplicative for legwise product, normalized at $\one$, and monotone under restriction.
\end{lemma}

We call $\widehat\lambda$ the stabilization of $\lambda$ and $\widehat\lambda(U)$ the stabilized value of $U$.

\begin{proof}
The tensor $\one\oplus U$ is positive, and hence its value is at least one.
So $\widehat\lambda(U)\ge0$.
If $U\preceq W$ then $\one\oplus U\preceq\one\oplus W$, which proves monotonicity.
For additivity, apply $\lambda$ to the identity of positive tensors
\[
  (\one\oplus U)\oplus(\one\oplus W)=\one\oplus(\one\oplus U\oplus W),
\]
which holds up to the usual reorderings.
The left side has value $\lambda(\one\oplus U)+\lambda(\one\oplus W)$ and the right side has value $1+\lambda(\one\oplus U\oplus W)$.
Subtracting the two copies of one gives $\widehat\lambda(U\oplus W)=\widehat\lambda(U)+\widehat\lambda(W)$.
For multiplication expand the product of the two positive tensors:
\[
  (\one\oplus U)\otimes(\one\oplus W)=\one\oplus U\oplus W\oplus(U\otimes W).
\]
By additivity and the multiplication law of the positive semiring,
\[
  1+\widehat\lambda(U)+\widehat\lambda(W)+\widehat\lambda(U\otimes W)=\bigl(1+\widehat\lambda(U)\bigr)\bigl(1+\widehat\lambda(W)\bigr),
\]
so multiplicativity follows.

Also, when $U,W$ have the same format, $U+W\preceq U\oplus W$ by summing the corresponding summands on every leg.
Hence the stabilization is subadditive for sums of tensors:
\begin{equation}\label{eq:S02:subadd}
  \widehat\lambda(U+W)\le\widehat\lambda(U)+\widehat\lambda(W).
\end{equation}

The extension agrees with $\lambda$ on positive tensors, because $\lambda(\one\oplus U)=1+\lambda(U)$ when $U$ is positive.
It sends zero to zero, since $\one\oplus0$ is $\one$ with zero padding and zero padding does not change a tensor.
It sends the unit to one.
Any additive extension $\mu$ of $\lambda$ has to take the indicated value on $U$, since $\mu(U)+1=\mu(\one\oplus U)=\lambda(\one\oplus U)$.
This proves uniqueness.
\end{proof}

Besides the subadditivity \eqref{eq:S02:subadd}, two consequences of the lemma are used repeatedly.
Firstly, for a scalar $a$ and a tensor $U$ we have $aU=[a]\otimes U$, so $\widehat\lambda(aU)=\widehat\lambda([a])\,\widehat\lambda(U)$.
Secondly, a nonzero tensor $U$ of rank $r$ is a restriction of $r\one$ by \eqref{eq:S02:rank-unit}, and $\widehat\lambda(0)=0$, so that
\begin{equation}\label{eq:S02:hat-rank}
  \widehat\lambda(U)\le R_A(U)\qquad\text{for every finite tensor }U,
\end{equation}
even when $U$ is not itself positive.

The values $\widehat\lambda([a])$ form a function on the ring $A$, and the properties of $\widehat\lambda$ put strong restrictions on it.
We introduce the space in which this function lives.

\begin{definition}\label{src:2.3:def1}
We write $\mathcal M(A)$ for the set of functions $\nu\colon A\to[0,1]$ with
\[
  \nu(0)=0,\qquad\nu(1)=1,\qquad\nu(ab)=\nu(a)\nu(b),\qquad\nu(a+b)\le\max\{\nu(a),\nu(b)\}.
\]
Its topology is that of pointwise convergence.
\end{definition}

The elements of $\mathcal M(A)$ are the bounded multiplicative non-archimedean seminorms of the ring $A$.
Bounded refers to the values being at most one, multiplicative to the third condition, and non-archimedean to the fourth, which is stronger than the triangle inequality.
The word seminorm is used because $\nu(a)$ may vanish for $a\ne0$.
The simplest examples come from prime ideals: for a prime ideal $\mathfrak p$ of $A$, the function that is $0$ on $\mathfrak p$ and $1$ outside it belongs to $\mathcal M(A)$.
We call it the trivial seminorm with kernel $\mathfrak p$.
An example with other values is the $p$-adic absolute value on $\Z$, which sends $0$ to $0$ and a nonzero integer $a$ to $p^{-v_p(a)}$, where $v_p(a)$ is the exponent of the prime $p$ in $a$.
These are seminorms on the ring, not norms of the coefficient vectors of polynomials.

\begin{proposition}\label{src:2.8}
Every $\lambda\in\Delta(A)$ induces an element of $\mathcal M(A)$ by
\[
  \nu_\lambda(a)=\widehat\lambda([a]).
\]
The induced map $\Delta(A)\to\mathcal M(A)$ is continuous.
Both spaces are compact Hausdorff.
\end{proposition}

We call $\nu_\lambda$ the seminorm of the character $\lambda$, or its scalar seminorm, and we call $\lambda\mapsto\nu_\lambda$ the scalar map.

\begin{proof}
The tensor $[a]$ is a restriction of $\one$, by multiplication with $a$ on one leg, so its stabilized value lies in $[0,1]$.
Scalar tensor products give multiplicativity, because $[a]\otimes[b]=[ab]$.
Scalar addition is a restriction from the direct sum, $[a+b]=[a]+[b]\preceq[a]\oplus[b]$, and this gives the ordinary triangle inequality $\nu_\lambda(a+b)\le\nu_\lambda(a)+\nu_\lambda(b)$.
Apply these properties to the binomial expansion of $(a+b)^n$:
\[
  \nu_\lambda(a+b)^n\le\sum_{j=0}^{n}\nu_\lambda\Bigl(\binom nj1_A\Bigr)\,\nu_\lambda(a)^j\,\nu_\lambda(b)^{n-j}\le(n+1)\max\bigl(\nu_\lambda(a),\nu_\lambda(b)\bigr)^n .
\]
Here the binomial scalar has value at most one regardless of the characteristic, like every element of $A$.
Taking $n$th roots and letting $n$ grow proves the non-archimedean inequality, including the case in which the right side is zero.
The normalizations $\nu_\lambda(0)=0$ and $\nu_\lambda(1)=1$ were proved in \cref{src:2.7}.

The scalar map $\lambda\mapsto\nu_\lambda$ is continuous because each of its coordinates is the evaluation at the positive tensor $\one\oplus[a]$ minus one.
The space $\Delta(A)$ is a subset of the product $\prod_{T\in\mathcal S(A)}[1,R_A(T)]$ by \eqref{eq:S02:char-rank}.
It is defined there by the normalization, the additivity and multiplicativity relations and the order relations, all of which are closed conditions.
So $\Delta(A)$ is a closed subset of the product.
Similarly $\mathcal M(A)$ is defined by closed conditions in $[0,1]^A$.
Compactness and the Hausdorff property follow from the compactness of the corresponding products.
The family of all finite tensors modulo equivalence is a set, so the index sets of these products are sets.
\end{proof}

\paragraph{Relation to Berkovich spectra.}
The space $\mathcal M(A)$ is a familiar object of non-archimedean geometry.
Give the ring $A$ its trivial norm, which is $1$ on every nonzero element and $0$ at zero.
This makes $A$ a Banach ring, and its spectrum in the sense of Berkovich \cite{Ber90} is the set of multiplicative seminorms on $A$ that are bounded by the norm, with the topology of pointwise convergence.
A multiplicative seminorm bounded by the trivial norm takes values in $[0,1]$, and by the argument with the binomial expansion in the proof above it satisfies the non-archimedean inequality.
So $\mathcal M(A)$ is the Berkovich spectrum of $A$ with its trivial norm.
The trivial seminorms embed the set of prime ideals of $A$ in this space, and $\nu\mapsto\ker\nu$ maps the space back onto the prime ideals.
For a discrete valuation ring the space is a segment, with the residue field at one end and the fraction field at the other, as we shall see in \cref{sec:src:2.6}.
In these terms, \cref{src:2.8} and \cref{src:2.9} below say that the asymptotic spectrum of tensors over $A$ maps continuously onto the Berkovich spectrum of $A$.
\Cref{src:2.10} says that the characters lying over a trivial seminorm are the ones that come from the residue field of its kernel, and \cref{src:14.1:cor3} says that for matrices the two spectra are homeomorphic.
The arithmetic of the ring thus enters the asymptotic theory of tensors through its analytic spectrum, and not through its prime ideals alone.

\subsection{Characters from flattenings over a valuation ring}
\label{sec:src:2.4}

\Cref{src:2.8} sends every character to a seminorm.
We now show that every seminorm $\nu\in\mathcal M(A)$ is obtained in this way.
Surjectivity requires more than a numerical function on scalar tensors: we need a character defined on all positive tensors.
We construct it from two ingredients, a valuation ring attached to $\nu$ and a matrix flattening.
Over a field the rank of a flattening is a spectral character.
Over a valuation ring a matrix has a diagonal form whose entries have sizes, and the character adds up these sizes where the rank would count the nonzero ones.
The construction will also show, for the example over a discrete valuation ring in \cref{sec:src:2.6}, that every seminorm with interior values is the seminorm of a character.

We describe the three objects that enter the statement.
The first is the valuation ring of a seminorm $\nu\in\mathcal M(A)$.
The kernel $\mathfrak p=\ker\nu=\{a\in A:\nu(a)=0\}$ is a prime ideal, the value $\nu(a)$ depends only on the class of $a$ modulo $\mathfrak p$, and the resulting function on the domain $A/\mathfrak p$ extends to its fraction field $K$ by $\abs{x/y}=\nu(x)/\nu(y)$.
These three facts are verified at the start of the proof below.
The function $\abs{\,\cdot\,}$ is a multiplicative non-archimedean norm on the field $K$, and it is no longer bounded by one.
Put
\[
  \mathcal O=\{x\in K:\abs{x}\le1\},\qquad\mathfrak n=\{x\in K:\abs{x}<1\}.
\]
These are a valuation ring and its maximal ideal: $\mathcal O$ is a subring of $K$ because the norm is multiplicative and non-archimedean, and for any nonzero $x\in K$, either $x$ or $x^{-1}$ has norm at most one.
The units of $\mathcal O$ are the elements of norm one.
Since $\nu\le1$, the composite $A\to A/\mathfrak p\to K$ takes its values in $\mathcal O$.
We call $\mathcal O$ the valuation ring associated with $\nu$.
For the trivial seminorm with kernel $\mathfrak p$ every nonzero element of $K$ has norm one, so $\mathcal O=K$ is the residue field $\kappa(\mathfrak p)=\Frac(A/\mathfrak p)$.
In general the norms of the nonzero elements form a subgroup of the positive real numbers that need not be discrete, so $\mathcal O$ need not be a discrete valuation ring and its ideals need not be principal.

The second object is a flattening.
Fix a nontrivial bipartition of the $m$ legs, that is, a partition of $\{1,\dots,m\}$ into two nonempty subsets $S$ and $S'$.
Grouping the legs in $S$ and the legs in $S'$ turns a tensor of order $m$ into a matrix, whose rows are indexed by the tuples $(i_j)_{j\in S}$ and whose columns are indexed by the tuples $(i_j)_{j\in S'}$.
This matrix is the flattening of the tensor along the bipartition.

The third object is a diagonal form.
Every finite matrix $M$ over $\mathcal O$ can be brought to a diagonal matrix by row and column operations that are invertible over $\mathcal O$, as over a principal ideal domain.
We call the result a Smith form of $M$ and its diagonal entries $d_1,d_2,\dots$ the Smith diagonal factors.
Their norms $\abs{d_i}$, arranged in decreasing order, do not depend on the choices made.
Both statements are part of the proof.

\begin{headline}
\begin{theorem}\label{src:2.9}
The map $\Delta(A)\to\mathcal M(A)$ of \cref{src:2.8} is surjective.
More precisely, fix $\nu\in\mathcal M(A)$ and a nontrivial bipartition of the $m$ legs.
Map the tensor to its matrix flattening over the valuation ring associated with $\nu$.
The sum of the norms of the finite Smith diagonal factors of that matrix defines a spectral character inducing $\nu$.
This construction works for nondiscrete real valuations and rectangular matrices.
\end{theorem}
\end{headline}

The proof rests on formula \eqref{eq:src:2.5} below.
The formula describes the norm of the $i$th diagonal factor without reference to a diagonal form, as the distance from the matrix to the matrices of rank less than $i$, measured by the largest norm of an entry.
Monotonicity under restriction is immediate from this description, because multiplication by matrices over $\mathcal O$ increases neither such distances nor ranks.
Additivity and multiplicativity are read off from the diagonal forms.

\begin{proof}
We begin with the three facts about $\nu$.
The set $\mathfrak p=\ker\nu$ is a prime ideal.
The seminorm inequality gives closure under addition.
Boundedness and multiplicativity give closure under multiplication by elements of $A$, since $\nu(ab)=\nu(a)\nu(b)=0$ when $\nu(b)=0$.
Multiplicativity gives primality: if $\nu(ab)=0$ then $\nu(a)=0$ or $\nu(b)=0$, and $1\notin\mathfrak p$.
By the seminorm inequality, two elements congruent modulo $\mathfrak p$ have equal values: if $a-b\in\mathfrak p$ then $\nu(a)\le\max\{\nu(b),\nu(a-b)\}=\nu(b)$, and symmetrically.
So $\nu$ induces a function on the domain $A/\mathfrak p$ that vanishes only at zero.
Extend this norm to the fraction field $K$ by taking ratios.
The extension is well defined, and the multiplicative and non-archimedean laws hold for it, as one sees by clearing denominators.
For instance $x/y=x'/y'$ means $xy'=x'y$, which gives $\nu(x)\nu(y')=\nu(x')\nu(y)$.
The ring $\mathcal O$ and its maximal ideal $\mathfrak n$ are as described before the theorem.

Next we diagonalize.
For a finite matrix $M$ over $\mathcal O$, choose a nonzero entry of maximal norm when possible.
It divides all other entries in $\mathcal O$, by the definition of the valuation ring: the quotient of another entry by it has norm at most one.
Row and column operations over $\mathcal O$ move it to the first pivot and clear its row and column.
These operations are invertible over $\mathcal O$.
The remaining entries have norm at most the pivot norm by the non-archimedean inequality.
Iterate on the remaining rows and columns.
The result is a diagonal matrix $PMQ$, with $P$ and $Q$ invertible over $\mathcal O$, whose nonzero entries $d_i$ have decreasing norms and are followed by zeros.
This finite argument does not require a discrete valuation or that every ideal be principal.

We check both the invariance of the norms $\abs{d_i}$ and their monotonicity under restriction.
For a matrix $M$ over $K$ write $\norm{M}_{\max}=\max_{ij}\abs{M_{ij}}$.
Multiplying by a matrix over $\mathcal O$ never increases that norm, again by the non-archimedean inequality.
Multiplication by invertible matrices over $\mathcal O$ is isometric, since their inverses also have entries of norm at most one.

Let $v_i=\abs{d_i}$, including zeros beyond the rank.
Then
\begin{equation}\label{eq:src:2.5}
  v_i=\inf\{\norm{M-N}_{\max}:\rank_KN<i\},
\end{equation}
where $N$ runs over the matrices over $K$ of the same shape as $M$.
Indeed one may reduce to the diagonal matrix by isometries, because $N\mapsto PNQ$ preserves ranks and distances.
So let $M$ be diagonal with entries $d_i$.
Keeping the first $i-1$ diagonal entries and replacing the others by zero gives a matrix of rank less than $i$ that attains error $v_i$.
Now let $v_i>0$, and suppose that an approximation $N$ of rank less than $i$ had smaller error.
Its leading submatrix of size $i\times i$ would equal $D_i-E$, with $D_i=\diag(d_1,\dots,d_i)$ and $\norm{E}_{\max}<v_i$.
The entries of $D_i^{-1}E$ lie in $\mathfrak n$, because $\abs{d_j}\ge v_i$ for $j\le i$.
So $I-D_i^{-1}E$ has determinant one modulo $\mathfrak n$ and is invertible.
Then $D_i-E=D_i(I-D_i^{-1}E)$ is invertible, which forces $N$ to have rank at least $i$, a contradiction.
If $v_i=0$, the matrix $M$ has rank less than $i$ and the assertion follows by taking $N=M$.
Thus the numbers $v_i$ are intrinsic to $M$, even for rectangular matrices, since the right side of \eqref{eq:src:2.5} does not mention a diagonal form.

For matrices $P,Q$ over $\mathcal O$, not necessarily square or invertible, the product $PNQ$ has rank less than $i$ whenever $N$ does, and $\norm{PMQ-PNQ}_{\max}\le\norm{M-N}_{\max}$.
Equation \eqref{eq:src:2.5} gives $v_i(PMQ)\le v_i(M)$.
Therefore the sum of the $v_i$ is monotone for arbitrary matrix restrictions over $\mathcal O$.
Direct sums concatenate the nonzero diagonal values, and Kronecker products multiply each pair of diagonal values.
Indeed, if $M$ and $M'$ have Smith forms $D$ and $D'$, then $D\oplus D'$ and $D\otimes D'$ are diagonal matrices obtained from $M\oplus M'$ and $M\otimes M'$ by invertible row and column operations, and a permutation arranges their entries by decreasing norm.
These operations give respectively addition and multiplication of the sums of the $v_i$.

Apply this matrix function to the fixed tensor flattening after the ring map $A\to\mathcal O$.
Legwise tensor restriction becomes left and right matrix multiplication over $\mathcal O$, by the Kronecker products of the leg maps in the two groups of legs.
A tensor direct sum flattens to the block diagonal direct sum up to zero rows and columns, and a legwise tensor product flattens to a Kronecker product up to permutations.
The resulting function on finite tensors is additive, multiplicative, nonnegative and monotone under restriction.
Its value at the scalar unit is one, so its restriction to positive tensors has values at least one and is a spectral character.
Its value on the scalar tensor $[a]$ is $\nu(a)$, the norm of the image of $a$ in $\mathcal O$, including when the image of $a$ vanishes.
By the uniqueness in \cref{src:2.7}, stabilization of this character gives the same function on arbitrary tensors.
So the seminorm of the character is $\nu$.
Hence every bounded seminorm is realized.
\end{proof}

\subsection{Characters whose seminorm takes only the values zero and one}
\label{sec:src:2.5}

The seminorms with values in $\{0,1\}$ are the trivial seminorms attached to the prime ideals of $A$.
Characters over the residue field $\kappa(\mathfrak p)=\Frac(A/\mathfrak p)$ of a prime $\mathfrak p$ give characters over $A$ with such a seminorm.
Here a character $\mu$ over a ring $B$ is pulled back along a ring map $A\to B$ to the character $T\mapsto\mu(T_B)$ over $A$, which is a spectral character because base change preserves restriction, direct sums and products.
It is tempting to identify a seminorm with values $0$ and $1$ with passage to the residue field and stop there.
Such an identification requires an additional argument at the level of tensors.
A coefficient of scalar value zero must contribute no spectral value to any tensor, and denominators of scalar value one must permit the extension of monotonicity under restriction.
We now prove both.

\begin{theorem}\label{src:2.10}
A character $\lambda\in\Delta(A)$ has scalar seminorm with values in $\{0,1\}$ if and only if it is pulled back along $A\to\kappa(\mathfrak p)=\Frac(A/\mathfrak p)$ from a spectral character over the residue field $\kappa(\mathfrak p)$, where $\mathfrak p=\ker\nu_\lambda$.
For the fixed given character and prime, the character over the residue field that extends it is unique.
This does not assert uniqueness of characters sharing a scalar seminorm.
\end{theorem}

The proof builds the character over the residue field in two steps, from $A$ to the domain $A/\mathfrak p$ and from this domain to its fraction field.
The first step uses that coefficients in $\mathfrak p$ have value zero.
The second uses that nonzero elements of $A/\mathfrak p$ have value one, so that denominators can be cleared without changing any value.

\begin{proof}
Suppose first that $\nu_\lambda$ has only the two values, and put $D=A/\mathfrak p$.
For every finite tensor $E$ with coordinates $E_\beta$, coordinate expansion expresses $E$ as the sum of its coordinate pure tensors, each a restriction of the scalar tensor with that coefficient.
By \cref{src:2.7} and the subadditivity \eqref{eq:S02:subadd} for tensor addition,
\begin{equation}\label{eq:S02:coord-bound}
  0\le\widehat\lambda(E)\le\sum_{\beta}\nu_\lambda(E_\beta).
\end{equation}
So every tensor $E$ all of whose coordinates lie in $\mathfrak p$ has stabilized value zero.
If two tensors $U,W$ of the same format have equal reductions over $D$, their difference and its negative have coordinates in $\mathfrak p$.
The subadditive inequalities in both directions, $\widehat\lambda(U)\le\widehat\lambda(W)+\widehat\lambda(U-W)$ and the same with $U$ and $W$ exchanged, give $\widehat\lambda(U)=\widehat\lambda(W)$.
Thus we can define a function $\psi_D$ on arbitrary finite tensors over $D$ by lifting all coordinates to $A$ and applying $\widehat\lambda$.
It is well defined, additive, multiplicative and normalized, because direct sums and products of lifts are lifts of direct sums and products.
Monotonicity under restriction also descends: lift the finitely many entries of the leg maps, apply them to a lift of the source, and use independence of the lift for the resulting target.
Every nonzero $d\in D$ has $\psi_D([d])=1$, because a lift of $d$ lies outside $\mathfrak p$ and $\nu_\lambda$ takes only the values zero and one.

Let $K=\Frac D$.
For a tensor $U$ over $K$, choose $s\in D\setminus\{0\}$ clearing its denominators, so that $sU$ is a tensor over $D$, and put
\[
  \psi_K(U)=\psi_D(sU).
\]
If $t$ is another choice, the equality $t(sU)=s(tU)$ and the scalar values one show that the two definitions agree: $\psi_D(sU)=\psi_D([t])\psi_D(sU)=\psi_D(t(sU))$, and likewise $\psi_D(tU)=\psi_D(s(tU))$.
A common denominator for addition and a product of denominators for tensor multiplication show that $\psi_K$ is additive and multiplicative.
To check monotonicity under restriction, suppose $U=(M_1\otimes\dots\otimes M_m)W$ over $K$.
Choose $s\ne0$ with $sW$ over $D$ and $e_j\ne0$ with $e_jM_j$ over $D$.
Then
\[
  s(e_1\cdots e_m)U=(e_1M_1\otimes\dots\otimes e_mM_m)(sW)
\]
is a restriction over $D$.
The element $s\,e_1\cdots e_m$ clears the denominators of $U$, so taking $\psi_D$ gives $\psi_K(U)\le\psi_K(W)$.
Consequently the restriction of $\psi_K$ to positive tensors is a spectral character on $K$.
Its pullback to $A$ is $\lambda$, since for a tensor $T$ over $A$ we may take $s=1$ and get $\psi_K(T_K)=\widehat\lambda(T)$.

Every nonzero scalar in a field is equivalent under restriction to the unit.
Hence any character over $K$ that pulls back to $\lambda$ must take the stabilized value one on all such scalars.
By stabilization and clearing of denominators it must then have the values just constructed on every tensor over $K$: its stabilized value at $U$ equals its stabilized value at $sU$, and this is the value of $\widehat\lambda$ at a lift of $sU$ to $A$.
This proves uniqueness of the extension of the given character.

Conversely, a character over $K=\kappa(\mathfrak p)$ pulled back to $A$ takes scalar value zero on $\mathfrak p$ and one off it, because the scalar tensor of an element of $\mathfrak p$ becomes the zero tensor over $K$ and that of any other element becomes equivalent to the unit.
These arguments prove the equivalence without conflating different characters above the same prime.
\end{proof}

\subsection{Diagonal tensors over a discrete valuation ring}
\label{sec:src:2.6}

We now work out the simplest case in which a ring has seminorms other than the trivial ones.
Let $V$ be a discrete valuation ring with uniformizer $\pi$, fraction field $K$, and residue field $k=V/(\pi)$.
The ring $V$ has two prime ideals, $(0)$ and $(\pi)$, with residue fields $K$ and $k$.
We determine all seminorms of $V$, compute the relative cost of one diagonal tensor with respect to another, and arrive at the example announced at the beginning of the section.
The calculation is complete, and it does not require a classification of the characters of $V$.

\begin{lemma}\label{src:2.6:lem1}
A bounded seminorm $\nu\in\mathcal M(V)$ is determined by the number $\theta=\nu(\pi)\in[0,1]$.
Conversely every $\theta\in[0,1]$ defines such a seminorm, with value $\theta^a$ on a nonzero element of valuation $a$ and zero on zero.
At $\theta=0$ use $0^0=1$.
\end{lemma}

\begin{proof}
Every nonzero element of $V$ is a unit times a nonnegative power of $\pi$.
A unit and its inverse have values at most one and product one, so a unit has value one.
Hence $\nu(u\pi^a)=\theta^a$ for a unit $u$ and an integer $a\ge0$.
Conversely, the function with these values is multiplicative because valuations add under multiplication.
It satisfies the non-archimedean inequality because the valuation of a sum is at least the smaller of the two valuations and $\theta\le1$.
\end{proof}

So the seminorms of $V$ correspond to the points $\theta$ of the interval $[0,1]$.
At $\theta=0$ the seminorm is the trivial one with kernel $(\pi)$, and at $\theta=1$ it is the trivial one with kernel $(0)$.
By \cref{src:2.10} the characters with $\theta=0$ are those pulled back from the residue field $k$, and the characters with $\theta=1$ are those pulled back from the fraction field $K$.
The endpoints thus yield the residue fields of the two primes.
For $0<\theta<1$ the seminorm takes values other than $0$ and $1$, and a character with such a seminorm is pulled back from neither field.
We refer to these as the interior values of $\theta$.

Recall that for order $m$ we write $\diag(u_1,\dots,u_s)=\sum_{i=1}^{s}u_ie_i^{\otimes m}$.
If some $u_i$ is a unit the diagonal tensor is positive, since projecting onto the $i$th coordinate and dividing by $u_i$ gives $\one$.
The next theorem computes the relative cost for diagonal tensors whose entries are powers of $\pi$.
The answer is the largest ratio of two polynomials in $\theta$ over the interval.

\begin{headline}
\begin{theorem}\label{src:2.11}
Let $a_1,\dots,a_s$ and $b_1,\dots,b_t$ be nonnegative integer lists, each containing zero.
Set
\[
  T=\diag(\pi^{a_1},\dots,\pi^{a_s}),\qquad Q=\diag(\pi^{b_1},\dots,\pi^{b_t}).
\]
Then
\begin{equation}\label{eq:src:2.6}
  \rho_V(T\mid Q)=\max\Bigl\{1,\ \max_{0\le\theta\le1}\frac{\sum_i\theta^{a_i}}{\sum_j\theta^{b_j}}\Bigr\}.
\end{equation}
\end{theorem}
\end{headline}

\begin{proof}
Both tensors are positive, because each list contains zero and $\pi^0=1$ is a unit.
A diagonal tensor is the direct sum of its scalar tensors.
By stabilization and the formula $\nu_\lambda(a)=\widehat\lambda([a])$ for the scalar seminorm, the values of $T$ and $Q$ under any $\lambda\in\Delta(V)$ are
\[
  \lambda(T)=\sum_i\widehat\lambda([\pi^{a_i}])=\sum_i\theta^{a_i},\qquad\lambda(Q)=\sum_j\theta^{b_j},\qquad\theta=\nu_\lambda(\pi).
\]
These are the numerator and the denominator in \eqref{eq:src:2.6}.
The denominator is at least one, and both functions are continuous on $[0,1]$, so the ratio has a maximum on the interval.
Every $\theta$ is realized by a character, by \cref{src:2.6:lem1,src:2.9}.
So the supremum of $\lambda(T)/\lambda(Q)$ over $\Delta(V)$ is the maximum over $\theta$ in \eqref{eq:src:2.6}.
Apply the formula of \cref{src:2.3} for the relative cost.
This calculation does not require a classification of the remaining values of the characters with interior $\theta$.
\end{proof}

We come to the example that motivates the study of tensors over rings by characters.
One might expect that a comparison of two tensors over $V$ is decided by the two fields attached to $V$.
The example shows that this fails for the relative cost, and the formula \eqref{eq:src:2.6} shows why.
The fraction field treats $\pi$ as a unit and the residue field treats it as zero, so neither can tell $\pi$ from $\pi^2$.
A character with an interior value $\theta$ gives the scalar tensor $[\pi]$ the size $\theta$ and the scalar tensor $[\pi^2]$ the smaller size $\theta^2$.

\begin{example}\label{src:2.12}
Set $T=\diag(1,\pi)$ and $Q=\diag(1,\pi^2)$.
Over the fraction field $K$ and over the residue field $k$ their relative costs are both one, whereas
\[
  \rho_V(T\mid Q)=\frac{1+\sqrt2}{2}>1 .
\]
We verify the three claims.
Over $K$, both nonzero diagonal coefficients are units, so the two diagonals are equivalent by scaling one leg: multiplying the second basis vector of one leg by $\pi^{-1}$ or by $\pi^{-2}$ turns $T_K$ and $Q_K$ into $\diag(1,1)$.
Each of $T_K$ and $Q_K$ is then a restriction of the other, all copy costs are one, and $\rho_K(T_K\mid Q_K)=1$.
Over $k$, both tensors reduce to $\diag(1,0)$, which is the unit $\one$ with zero padding.
Again the two tensors are equivalent and $\rho_k(T_k\mid Q_k)=1$.
Over $V$, the formula \eqref{eq:src:2.6} gives the maximum of $(1+\theta)/(1+\theta^2)$ on $[0,1]$.
The derivative has numerator $1-2\theta-\theta^2$, so the maximum occurs at $\theta=\sqrt2-1$, with value $(1+\sqrt2)/2$.
The endpoints $\theta=0$ and $\theta=1$ both give one.
The arithmetic obstruction thus persists under tensor powers, even though neither of the two fields detects it.
\end{example}

\begin{figure}[ht]
\centering
\begin{tikzpicture}[x=7cm,y=14cm]
  \draw[->,black!45] (0,0) -- (1.12,0) node[right,black] {$\theta$};
  \draw[->,black!45] (0,0) -- (0,0.27) node[above,black] {$\lambda(T)/\lambda(Q)$};
  \draw[dashed,black!45] (0,0.2071) -- (0.4142,0.2071) -- (0.4142,0);
  \draw[thick,domain=0:1,samples=101,smooth] plot (\x,{(1+\x)/(1+\x*\x)-1});
  \fill (0,0) circle (1.6pt);
  \fill (1,0) circle (1.6pt);
  \fill (0.4142,0.2071) circle (1.6pt);
  \node[above] at (0.4142,0.2171) {$\dfrac{1+\sqrt2}{2}$};
  \node[left] at (0,0) {$1$};
  \node[below] at (0,-0.008) {$0$};
  \node[below] at (0.4142,-0.008) {$\sqrt2-1$};
  \node[below] at (1,-0.008) {$1$};
  \node[below] at (0,-0.055) {residue field};
  \node[below] at (1,-0.055) {fraction field};
\end{tikzpicture}
\caption{The ratio for $T=\diag(1,\pi)$ and $Q=\diag(1,\pi^2)$.
Both field characters see ratio one.
The maximum at an interior valuation determines the arithmetic copy cost.
The baseline on the vertical axis is one.}
\label{loc:S02:fig-ratio}
\end{figure}
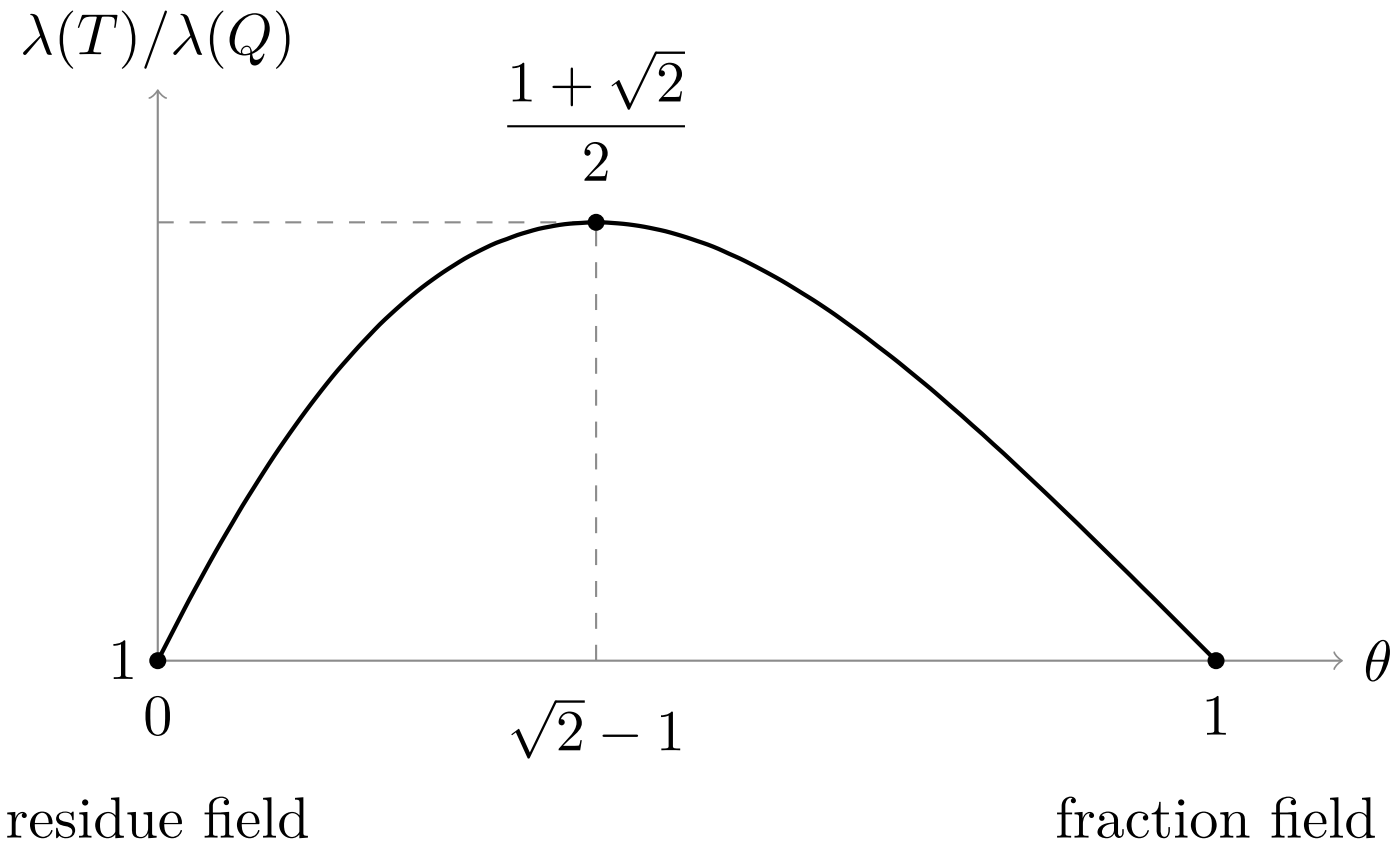

The example can be made quantitative for each power.
By \cref{src:2.9} there is a character $\lambda$ over $V$ with $\nu_\lambda(\pi)=\sqrt2-1$, and the inequality \eqref{eq:S02:char-lower} applied to it gives
\[
  c_V(n;T\mid Q)\ \ge\ \Bigl(\frac{\lambda(T)}{\lambda(Q)}\Bigr)^{n}=\Bigl(\frac{1+\sqrt2}{2}\Bigr)^{n}\qquad\text{for every }n\ge1 .
\]
So a restriction from copies of $Q^{\otimes n}$ to $T^{\otimes n}$ over $V$ needs exponentially many copies, while one copy suffices over $K$ and over $k$.
\Cref{loc:S02:fig-ratio} shows the ratio $\lambda(T)/\lambda(Q)$ as a function of $\theta$.

\begin{remark}\label{src:2.6:rem1}
The counterexample is about the relative copy cost at equal powers.
It is not a counterexample to a formula that gives the ordinary asymptotic rank over a ring as a maximum over the residue fields of all its primes, such as the one that \cref{src:3.3} proves for algebras over a field and for rings of finite characteristic.
Both these diagonals have ordinary asymptotic rank two, as their flattenings over the fraction field $K$ already show.
\end{remark}

\subsection{Rank over a discrete valuation ring and ranks at finite precision}
\label{sec:src:2.7}

The previous example explains why a theory of tensors over rings must control the characters with interior values of $\theta$.
It also suggests a usable way of doing so.
Over the fraction field $K$ a decomposition of $T^{\otimes n}$ may have denominators, which are powers of $\pi$.
Modulo a power $\pi^j$ a decomposition is exact up to an error divisible by $\pi^j$.
The theorem of this subsection trades the first kind of decomposition against the second, with a precision $j$ that grows linearly in $n$.
We keep the notation $V$, $\pi$, $K$ of \cref{sec:src:2.6}.

For a tensor $T$ of fixed format, choose an integer $D_0\ge1$ such that any tensor of the format of $T^{\otimes n}$ has rank at most $D_0^n$ over every base ring.
The product of the original leg dimensions is one such choice, by coordinate expansion.

\begin{definition}\label{src:2.7:def1}
For a tensor $T$ over $V$ and a real number $\alpha>0$ set
\begin{equation}\label{eq:src:2.7}
  L_\alpha(T)=\liminf_{n\to\infty}R_{V/(\pi^{\lceil\alpha n\rceil})}(T^{\otimes n})^{1/n}.
\end{equation}
\end{definition}

Here $T^{\otimes n}$ is read in the quotient ring $V/(\pi^{\lceil\alpha n\rceil})$.
These are exact ranks in specified coefficient rings of finite precision, not approximate ranks over the fraction field.
The number $\alpha$ is the slope at which the precision grows with the power.

The theorem says that the fraction field and these ranks at linearly growing precision together determine the asymptotic rank over $V$.

\begin{theorem}\label{src:2.13}
For positive $T$ over $V$,
\begin{equation}\label{eq:src:2.8}
  \tR_V(T)=\max\Bigl\{\tR_K(T),\ \sup_{\alpha>0}L_\alpha(T)\Bigr\}.
\end{equation}
\end{theorem}

By the duality of \cref{src:2.1} it is enough to bound every character $\lambda$ by the right side.
A character with $\theta=\nu_\lambda(\pi)=1$ comes from $K$.
A character with $\theta<1$ damps every multiple of $\pi^j$ by the factor $\theta^j$.
We write $T^{\otimes n}$ as a tensor of small rank plus $\pi^j$ times an error.
The error has rank at most $D_0^n$, and its contribution $\theta^jD_0^n$ becomes negligible when $j$ grows linearly in $n$ with a large enough slope.

\begin{proof}
Base change gives the lower bound for each term on the right.
Indeed $R_K(T_K^{\otimes n})$ and $R_{V/(\pi^j)}(T^{\otimes n})$ are at most $R_V(T^{\otimes n})$ for all $n$ and $j$, so $\tR_K(T)\le\tR_V(T)$ and $L_\alpha(T)\le\tR_V(T)$.
Positivity descends to each quotient $V/(\pi^j)$, which is a nonzero ring.
So the rank of $T^{\otimes n}$ in each quotient is at least one, and $L_\alpha(T)\ge1$.

For $j\ge1$, take a rank decomposition of $T^{\otimes n}$ modulo $\pi^j$ with $R_{V/(\pi^j)}(T^{\otimes n})$ terms, and lift each of the finitely many coordinates of its factors to $V$.
Let $S_{n,j}$ be the sum of the lifted pure tensors.
Then
\[
  T^{\otimes n}=S_{n,j}+\pi^jE_{n,j}
\]
for a tensor $E_{n,j}$ over $V$.
The rank of $S_{n,j}$ is at most that modular rank, and $R_V(E_{n,j})\le D_0^n$.
For any spectral character $\lambda$ with $\theta=\nu_\lambda(\pi)$, stabilization, subadditivity and multiplication by a scalar tensor give
\begin{equation}\label{eq:src:2.9}
  \lambda(T)^n\le R_{V/(\pi^j)}(T^{\otimes n})+\theta^jD_0^n .
\end{equation}
In detail, $\lambda(T)^n=\widehat\lambda(T^{\otimes n})\le\widehat\lambda(S_{n,j})+\widehat\lambda([\pi^j]\otimes E_{n,j})$ by \eqref{eq:S02:subadd}, and the last term equals $\theta^j\,\widehat\lambda(E_{n,j})$.
We have used here the bound $\widehat\lambda(U)\le R_V(U)$ of \eqref{eq:S02:hat-rank} for $U=S_{n,j}$ and $U=E_{n,j}$.
It is an immediate consequence of restriction from a diagonal tensor, and it holds even when $U$ is not itself positive.

If $\theta=1$, the seminorm $\nu_\lambda$ is the trivial one with kernel $(0)$, and \cref{src:2.10} factors the character through $K$.
Therefore $\lambda(T)\le\tR_K(T)$, by \cref{src:2.1} over the field $K$.
If $0\le\theta<1$, choose a fixed $\alpha>0$ so that $D_0\theta^\alpha<1$.
At $\theta=0$ any $\alpha>0$ works.
Substitute $j=\lceil\alpha n\rceil$ in \eqref{eq:src:2.9} and take $n$th roots along a subsequence realizing the liminf in \eqref{eq:src:2.7}.
The second term is at most $(D_0\theta^\alpha)^n$, so it has limiting root at most $D_0\theta^\alpha<1$.
The first term has limiting root $L_\alpha(T)\ge1$.
Thus
\[
  \lambda(T)\le L_\alpha(T).
\]
The choice of $\alpha$ can depend on the character.
This estimate, together with the case of the fraction field, bounds every character by the right side of \eqref{eq:src:2.8}.
\Cref{src:2.1} gives the upper bound on ordinary asymptotic rank.
There is no interchange of a liminf with a supremum over characters.
\end{proof}

\section{Valuation rings and the asymptotic spectrum}

This section continues \cref{sec:src:2} and keeps its conventions.
The ring $A$ is a nonzero commutative ring with unit, tensors have a fixed order $m\ge2$, the set of spectral characters is $\Delta(A)$, and the set of bounded seminorms is $\mathcal M(A)$.
In \cref{sec:src:2} we attached to every character $\lambda$ its seminorm $\nu_\lambda$.
We saw in \cref{src:2.10} that a character whose seminorm takes only the values $0$ and $1$ is pulled back from a unique character over a residue field of $A$.
Characters whose seminorm takes other values were left aside there, although \cref{src:2.12} shows that such characters can decide a relative cost.

The first part of this section, \cref{sec:src:14.1}, treats all seminorms at once.
Every character is pulled back from a unique character over the valuation ring of its own seminorm, the ring that served in \cref{src:2.9} to construct characters.
For a seminorm with values $0$ and $1$ this valuation ring is a residue field, and the statement becomes that of \cref{src:2.10}.
Two consequences follow.
Firstly, the asymptotic rank and the relative cost over $A$ are maxima of the same quantities over valuation rings.
Secondly, for tensors of order two the spectrum is described completely.
On the way we remove the hypothesis that targets are positive from the duality formulas of \cref{sec:src:2}, and we extend the formula for diagonal tensors of \cref{src:2.11} to every ring.

The second part, \cref{sec:src:14.2}, extends \cref{src:2.13}.
That theorem computed the asymptotic rank over a discrete valuation ring from the fraction field and from ranks modulo powers of the uniformizer.
The extension covers valuation rings of real valuations that are not discrete, in which the ideals that replace the powers of the uniformizer need not be principal.
It also covers the relative cost.

\subsection{Characters and the valuation ring of their seminorm}
\label{sec:src:14.1}

The map $\lambda\mapsto\nu_\lambda$ of \cref{src:2.8}, from characters to seminorms, has a stronger structural interpretation than its surjectivity.
A spectral character can be extended to the valuation ring given by its own scalar seminorm.
This holds for seminorms with interior values, that is, values strictly between $0$ and $1$, and not only for the seminorms with values $0$ and $1$ of \cref{src:2.10}.

We use the notation of \cref{sec:src:2.4}.
For $\nu\in\mathcal M(A)$ the kernel $\ker\nu$ is a prime ideal, $D=A/\ker\nu$ is a domain with fraction field $K$, and $\nu$ extends to a multiplicative non-archimedean norm $\abs{\,\cdot\,}$ on $K$.
The valuation ring associated with $\nu$ was written $\mathcal O$ there.
From now on the seminorm varies, and we write
\[
  \mathcal O_\nu=\{x\in K:\abs x\le1\}.
\]
It contains $D$, and the ring map $A\to\mathcal O_\nu$ is the quotient map $A\to D$ followed by the inclusion.
For a ring map $A\to B$ and a character $\mu\in\Delta(B)$, the restriction of $\mu$ to $A$ is its pullback $T\mapsto\mu(T_B)$, as in \cref{sec:src:2.5}.
The stabilization of the pullback is the pullback of the stabilization, $U\mapsto\widehat\mu(U_B)$, because base change commutes with direct sums.

\subsubsection{The extension theorem}

The proof of \cref{src:2.10} extended a character from the domain $D$ to its fraction field by clearing denominators.
This was possible because every nonzero element of $D$ had value one there, so that multiplying a tensor or a leg map by such an element changed no value.
For a general seminorm the denominators can have values smaller than one.
We therefore need to know how the value of a tensor changes under leg maps whose entries are small in the seminorm.
The next lemma answers this.
It sharpens monotonicity under restriction: all entries of a leg map over $A$ have seminorm at most one, and if the entries of the $i$th leg map have seminorm at most $c_i$, the value is multiplied by at most $\prod_ic_i$.

\begin{lemma}\label{src:14.1:lem1}
Fix a tensor spectral character $\lambda\in\Delta(A)$ and its stabilization $\widehat\lambda$ to arbitrary finite tensors, and put $\nu=\nu_\lambda$ for its scalar seminorm.
For leg maps $L_i$ over $A$, write $c_i=\max_{a,b}\nu((L_i)_{ab})$.
Then every finite tensor $T$ satisfies
\begin{equation}\label{eq:S03:weighted}
  \widehat\lambda\Bigl(\bigl(\bigotimes_iL_i\bigr)T\Bigr)\le\Bigl(\prod_ic_i\Bigr)\widehat\lambda(T).
\end{equation}
\end{lemma}

\begin{proof}
We use the grouping of monomials from the proof of \cref{src:2.4}.
Take the $N$th legwise power of the restriction:
\[
  \Bigl(\bigl(\bigotimes_iL_i\bigr)T\Bigr)^{\otimes N}=\Bigl(\bigotimes_iL_i^{\otimes N}\Bigr)T^{\otimes N}.
\]
List the finitely many scalar entries of each fixed $L_i$ with formal distinct labels, and let $b_i$ be their number.
Every entry of $L_i^{\otimes N}$ is a product of $N$ entries of $L_i$.
Grouping the entries of $L_i^{\otimes N}$ according to the multiplicity vector $\alpha$ of the labels expands it as a sum
\[
  L_i^{\otimes N}=\sum_{\abs\alpha=N}w_{i,\alpha}\,I_{i,\alpha}
\]
of scalar monomial weights $w_{i,\alpha}$ times indicator matrices $I_{i,\alpha}$ with entries zero and one.
There are polynomially many such weights in $N$ for each fixed list, at most $\binom{N+b_i-1}{b_i-1}$, and each weight has $\nu$-value at most $c_i^N$.
Expanding over the legs gives
\[
  \Bigl(\bigotimes_iL_i^{\otimes N}\Bigr)T^{\otimes N}=\sum_{\alpha_1,\dots,\alpha_m}\Bigl(\prod_iw_{i,\alpha_i}\Bigr)\Bigl(\bigotimes_iI_{i,\alpha_i}\Bigr)T^{\otimes N}.
\]
Each tensor $(\bigotimes_iI_{i,\alpha_i})T^{\otimes N}$ is a restriction of $T^{\otimes N}$ by indicator maps, so its stabilized character value is at most $\widehat\lambda(T)^N$.
Multiplication by its scalar weight multiplies this value by the $\nu$-value of the scalar, which is at most $\prod_ic_i^N$.
Subadditivity, in the form \eqref{eq:S02:subadd} proved with \cref{src:2.7}, gives the bound
\[
  \widehat\lambda\Bigl(\bigl(\bigotimes_iL_i\bigr)T\Bigr)^{N}\le\poly(N)\Bigl(\prod_ic_i\Bigr)^{N}\widehat\lambda(T)^N,
\]
where $\poly(N)=\prod_i\binom{N+b_i-1}{b_i-1}$ is the number of summands.
If a bound on the right is zero the stated inequality is immediate.
Otherwise take $N$th roots and let $N$ grow.
\end{proof}

The theorem identifies the characters over $A$ with seminorm $\nu$ with the characters over $\mathcal O_\nu$ whose seminorm is the norm of $K$.
So the characters above a seminorm are objects over a valuation ring, and they can be studied there.

\begin{theorem}\label{src:14.1:thm1}
Let $\nu\in\mathcal M(A)$ be a bounded multiplicative non-archimedean seminorm.
Put $D=A/\ker\nu$, let $K=\Frac D$, extend $\nu$ to the norm $\abs{\,\cdot\,}$ on $K$, and set $\mathcal O_\nu=\{x\in K:\abs x\le1\}$.
Restriction from $\mathcal O_\nu$ to $A$ induces a bijection
\[
  \bigl\{\mu\in\Delta(\mathcal O_\nu):\nu_\mu=\abs{\,\cdot\,}\big|_{\mathcal O_\nu}\bigr\}\longrightarrow\bigl\{\lambda\in\Delta(A):\nu_\lambda=\nu\bigr\}.
\]
The bijection is a homeomorphism of these fibers with their topologies of pointwise convergence.
\end{theorem}

The inverse map is built in two steps, as in the proof of \cref{src:2.10}.
The stabilization descends from $A$ to the domain $D$, because coefficients in $\ker\nu$ contribute nothing.
It then extends from $D$ to tensors over $K$ by the formula $L(U)=\widehat\lambda(aU)/\abs a$, where $a$ is a common denominator.
The division by $\abs a$ compensates the loss of value caused by the multiplication with $a$.
\Cref{src:14.1:lem1} is what makes $L$ monotone for leg maps with entries in $\mathcal O_\nu$.

\begin{proof}
The map is well defined: if $\mu\in\Delta(\mathcal O_\nu)$ has seminorm $\abs{\,\cdot\,}$, its restriction $\lambda$ to $A$ has $\nu_\lambda(a)=\widehat\mu([\bar a])=\abs{\bar a}=\nu(a)$, where $\bar a$ is the image of $a$ in $D$.

Start with $\lambda$ on the right.
A tensor whose entries are all in $\ker\nu$ has stabilized value zero.
To see this, express it as a sum of scaled coordinate pure tensors and use subadditivity and the zero scalar values, as in \eqref{eq:S02:coord-bound}.
If tensors of the same format differ by such a tensor, subadditivity in both directions gives equal stabilized values.
The function $\widehat\lambda$ therefore descends to finite arrays over the domain $D$.
It does so compatibly with all its operations, since maps and tensor arrays over $D$ can be lifted entrywise to $A$.
This includes the weighted restriction inequality \eqref{eq:S03:weighted}, in which the numbers $c_i$ are now the largest norms of the entries of the leg maps over $D$.
We keep the notation $\widehat\lambda$ for the descended function.
Its value on a scalar tensor $[d]$ is $\abs d$.

For a tensor $U$ over $K$, choose a common nonzero denominator $a\in D$ with $aU$ over $D$, and define
\begin{equation}\label{eq:S03:L-def}
  L(U)=\frac{\widehat\lambda(aU)}{\abs a}.
\end{equation}
This is independent of the denominator.
For another such denominator $b$, equality of $b(aU)$ and $a(bU)$ and multiplicativity with scalar tensors give $\abs b\,\widehat\lambda(aU)=\abs a\,\widehat\lambda(bU)$, which is the equality of the two ratios.
The function $L$ is nonnegative.
It is additive under direct sum and multiplicative under legwise tensor product, by clearing common denominators: if $a$ clears $U$ and $b$ clears $W$, then $ab(U\otimes W)=aU\otimes bW$ and $ab(U\oplus W)=b(aU)\oplus a(bW)$.
It sends the unit to one and the scalar tensor $[x]$ to $\abs x$.

Weighted restriction also extends to $K$.
Let $U$ be a tensor and $L_i$ leg maps over $K$, and let $c_i$ be the largest norm of an entry of $L_i$.
Clear a denominator $a$ for the tensor and denominators $b_i$ for its leg maps, apply the weighted inequality over $D$ to the tensor $aU$ and the maps $b_iL_i$, and divide by $\abs a\prod_i\abs{b_i}$.
Since $\bigl(\bigotimes_ib_iL_i\bigr)(aU)=a\prod_ib_i\cdot\bigl(\bigotimes_iL_i\bigr)U$ and the entries of $b_iL_i$ have norm at most $\abs{b_i}c_i$, the result is
\[
  L\Bigl(\bigl(\bigotimes_iL_i\bigr)U\Bigr)\le\Bigl(\prod_ic_i\Bigr)L(U).
\]
In particular $L$ is monotone under restriction for maps whose matrices are over $\mathcal O_\nu$, since their entry norms are at most one.
Its restriction to positive tensors over $\mathcal O_\nu$ takes values at least one, and is spectral.
Call this character $\mu$.
The function $L$ on tensors over $\mathcal O_\nu$ is an additive extension of $\mu$, so it is the stabilization $\widehat\mu$ by the uniqueness in \cref{src:2.7}.
Hence the resulting character induces the specified norm, $\nu_\mu(x)=L([x])=\abs x$.
It restricts to the original character, because for a tensor $T$ over $A$ the denominator $a=1$ gives $L(T_K)=\widehat\lambda(T)$.

Conversely, suppose that a spectral character $\mu'$ over $\mathcal O_\nu$ restricts to $\lambda$ and induces that norm.
Its stabilized value on any tensor $U$ over $\mathcal O_\nu$ is forced by multiplicativity with a common denominator $a\in D$ to equal the displayed ratio \eqref{eq:S03:L-def}.
Indeed $\abs a\,\widehat{\mu'}(U)=\widehat{\mu'}(aU)$, and $\widehat{\mu'}(aU)$ is the value of $\widehat\lambda$ at a lift of $aU$ to $A$, because $\mu'$ restricts to $\lambda$.
This proves existence and uniqueness, so the map of the theorem is a bijection.

Restriction is continuous in the pointwise topologies.
The extension formula evaluates each fixed tensor using a fixed denominator and a fixed scalar value $\abs a$, so the value of the extension at a fixed tensor depends continuously on $\lambda$.
The inverse is therefore continuous as well.
\end{proof}

The same statement holds with the completion of the valued field $K$ in place of $K$.

\begin{corollary}\label{src:14.1:cor1}
In the setting of \cref{src:14.1:thm1}, let $\widehat{\mathcal O}_\nu$ be the valuation ring of the completion of $(K,\abs{\,\cdot\,})$.
The same extension holds uniquely to $\widehat{\mathcal O}_\nu$, among characters inducing the completed norm.
Restriction gives a homeomorphism on the specified norm fibers, that is, from the set of characters over $\widehat{\mathcal O}_\nu$ whose seminorm is the completed norm onto the set of $\lambda\in\Delta(A)$ with $\nu_\lambda=\nu$.
\end{corollary}

\begin{proof}
Let $\lambda\in\Delta(A)$ with $\nu_\lambda=\nu$, and let $L$ be the function on arrays over the fraction field $K$ constructed in the proof of \cref{src:14.1:thm1}.
It is subadditive for ordinary tensor sums: clear denominators and use subadditivity over $D$.
Hence for arrays $T,U$ of the same fixed format, coordinate expansion gives
\begin{equation}\label{eq:S03:lipschitz}
  \abs{L(T)-L(U)}\le L(T-U)\le D_0\max_\beta\abs{T_\beta-U_\beta},
\end{equation}
where $D_0$ is the number of coordinates of that format.
The second inequality holds because each coordinate tensor of $T-U$ is a restriction of the scalar tensor with the same entry by maps with entries zero and one.
The first inequality also uses $L(-W)=L(W)$, which holds since $\abs{-1}=1$.
On the left of \eqref{eq:S03:lipschitz} the bars denote the absolute value of a real number, and on the right the norm of $K$.

Thus $L$ extends uniquely by continuity to every finite array format over the completion.
Direct sums, tensor products, and weighted restriction are continuous under entrywise convergence, so the identities and the inequality extend by density.
Restricting to arrays and maps over $\widehat{\mathcal O}_\nu$ gives a spectral character, with the specified scalar norm.
It restricts to $\lambda$, because it restricts to the character $\mu$ over $\mathcal O_\nu$ of the theorem.

Any competing character over $\widehat{\mathcal O}_\nu$ that induces the completed norm and restricts to $\lambda$ agrees with $L$ on arrays over $\mathcal O_\nu$, by the uniqueness in \cref{src:14.1:thm1}.
It obeys the same uniform Lipschitz bound \eqref{eq:S03:lipschitz} on fixed formats, by subadditivity and coordinate expansion over $\widehat{\mathcal O}_\nu$.
An array over $\widehat{\mathcal O}_\nu$ is an entrywise limit of arrays over $\mathcal O_\nu$, since an element of $K$ that is close enough to an element of norm at most one has norm at most one itself.
Hence the competing character agrees with $L$ by density.

Restriction of characters is continuous.
The inverse extension map on the norm fiber is continuous in the pointwise topology as well.
To see this, approximate a fixed completed array by arrays over $K$.
The Lipschitz estimates above are uniform over the characters inducing that fixed norm, so the value at the completed array is a uniform limit of functions of $\lambda$ that are continuous by \cref{src:14.1:thm1}.
\end{proof}

\subsubsection{Targets that are not positive}

\Cref{src:2.3} and the formula for the asymptotic rank in \cref{src:2.1} were stated for positive targets.
With the stabilization of \cref{src:2.7} both formulas extend from positive targets to arbitrary finite targets.
We prove this before we draw consequences from the extension theorem, so that those consequences need no artificial positivity condition on the target.

\begin{lemma}\label{src:14.1:lem2}
For positive sources $Q$ and arbitrary finite targets $T$,
\begin{equation}\label{eq:S03:dual-arb}
  \rho_A(T\mid Q)=\max\Bigl(1,\ \sup_{\lambda\in\Delta(A)}\frac{\widehat\lambda(T)}{\lambda(Q)}\Bigr).
\end{equation}
For arbitrary finite $T$, $\tR_A(T)=\sup_{\lambda\in\Delta(A)}\widehat\lambda(T)$.
\end{lemma}

\begin{proof}
The lower bound for the relative cost follows from monotonicity and multiplicativity of $\widehat\lambda$.
If $T^{\otimes n}\preceq_A rQ^{\otimes n}$ with $r=c_A(n;T\mid Q)$, then $\widehat\lambda(T)^n\le r\,\lambda(Q)^n$, and taking roots gives $\widehat\lambda(T)/\lambda(Q)\le\rho_A(T\mid Q)$.
The lower bound by one holds because at least one copy is always counted.

Let $C$ be the right side of \eqref{eq:S03:dual-arb}.
It is finite, since $\widehat\lambda(T)\le R_A(T)$ by \eqref{eq:S02:hat-rank} and $\lambda(Q)\ge1$.
For every positive integer $k$ and every character,
\[
  \lambda(\one\oplus T^{\otimes k})=1+\widehat\lambda(T)^k\le(1+C^k)\,\lambda(Q^{\otimes k}).
\]
Here we used $\widehat\lambda(T)\le C\lambda(Q)$ and $1\le\lambda(Q)^k$.
The tensor $\one\oplus T^{\otimes k}$ is positive.
Apply the duality of \cref{src:2.1} to this positive target and to the positive source, to compare $\one\oplus T^{\otimes k}$ asymptotically with $\lceil1+C^k\rceil$ copies of $Q^{\otimes k}$:
\[
  \one\oplus T^{\otimes k}\preceq_{\mathrm{as},A}\lceil1+C^k\rceil\,Q^{\otimes k}.
\]
Restrict the target to $T^{\otimes k}$, which is a summand of $\one\oplus T^{\otimes k}$, so that every power of $T^{\otimes k}$ is a restriction of the same power of $\one\oplus T^{\otimes k}$.
Then use the same argument on powers as in the proof of \cref{src:2.3}: there are positive integers $u_n$ with $u_n^{1/n}\to1$ and $T^{\otimes kn}\preceq_A u_n\lceil1+C^k\rceil^nQ^{\otimes kn}$.
It follows that
\[
  \rho_A(T\mid Q)\le\lceil1+C^k\rceil^{1/k}.
\]
Let $k$ grow.
The right side tends to $C$ because $C\ge1$.

For ordinary rank, use $Q=\one$.
Tensor-nilpotent targets have asymptotic rank zero, and all stabilized characters vanish on them, since $\widehat\lambda(T)^n=\widehat\lambda(T^{\otimes n})$.
Otherwise at least one coefficient of $T$ is not nilpotent.
The reason is that a finite list of nilpotents generates a nilpotent ideal, and the entries of the powers of $T$ are products of entries of $T$.
A coefficient that is not nilpotent lies outside some prime ideal $\mathfrak p$, so the tensor has a nonzero image over the residue field $\kappa(\mathfrak p)$.
A character over that field, pulled back to $A$, has stabilized value at least one on $T$, because a nonzero tensor over a field restricts to $\one$.
Such a character exists by \cref{src:2.9}.
In this case the supremum of the $\widehat\lambda(T)$ is at least one, so the maximum with one in \eqref{eq:S03:dual-arb} is redundant.
Moreover the relative cost with source $\one$ equals the ordinary asymptotic rank, as $T$ is not tensor-nilpotent.
This proves both assertions.
\end{proof}

A first use of the lemma is the formula for diagonal tensors.
\Cref{src:2.11} treated diagonal tensors over a discrete valuation ring whose entries are powers of the uniformizer.
The formula holds over an arbitrary ring and for arbitrary scalar entries, with the seminorms of the ring in the place of the parameter $\theta$.

\begin{proposition}\label{src:14.1:prop1}
Let $D_T=\diag(a_i)$ and $D_Q=\diag(b_j)$ be diagonal tensors over $A$ such that the ideal generated by the $b_j$ is equal to $A$; equivalently, $D_Q$ is positive.
Then
\begin{equation}\label{eq:S03:diag}
  \rho_A(D_T\mid D_Q)=\max\Bigl(1,\ \max_{\nu\in\mathcal M(A)}\frac{\sum_i\nu(a_i)}{\sum_j\nu(b_j)}\Bigr).
\end{equation}
\end{proposition}

\begin{proof}
Positivity of the source is equivalent to the ideal condition, by the scalar equation that expresses the restriction.
Leg maps from $D_Q$ to $\one$ are row vectors $x^{(1)},\dots,x^{(m)}$, and they send $D_Q$ to the scalar $\sum_jb_j\,x^{(1)}_j\cdots x^{(m)}_j$.
If this scalar is one, the $b_j$ generate the unit ideal.
Conversely, given a B\'ezout combination $\sum_jy_jb_j=1$, absorb it into the first leg by $x^{(1)}=y$, and use the maps with all entries one on the other legs.

A spectral character takes a stabilized diagonal tensor to the sum of its scalar seminorm values, because a diagonal tensor is the direct sum of its scalar tensors.
So $\widehat\lambda(D_T)=\sum_i\nu_\lambda(a_i)$ and $\lambda(D_Q)=\sum_j\nu_\lambda(b_j)$.
The unit ideal condition ensures that at least one $\nu(b_j)$ equals one for every bounded non-archimedean seminorm $\nu$: from $\sum_jy_jb_j=1$ we get $1=\nu(1)\le\max_j\nu(y_j)\nu(b_j)\le\max_j\nu(b_j)$.
Hence the denominator is positive.
Every seminorm occurs as the seminorm of a character, by \cref{src:2.9}.
So the supremum in \eqref{eq:S03:dual-arb} over the characters is the supremum of the ratio in \eqref{eq:S03:diag} over $\mathcal M(A)$.
The ratio is a continuous function on the compact space $\mathcal M(A)$, hence the supremum is a maximum.
\end{proof}

\subsubsection{A local-to-global formula over valuation rings}

The extension theorem turns every character over $A$ into a character over a valuation ring.
Together with the duality for arbitrary targets this reduces the computation of asymptotic rank and relative cost over $A$ to the same computation over the valuation rings $\mathcal O_\nu$.
It is a local-to-global formula of the same shape as the one in \cref{src:3.1} below, where the maximum runs over the localizations of $A$ at its maximal ideals.

\begin{corollary}\label{src:14.1:cor2}
For every nonzero commutative unital ring $A$, every finite tensor $T$, and every positive source $Q$,
\begin{equation}\label{eq:S03:ltg}
  \tR_A(T)=\max_{\nu\in\mathcal M(A)}\tR_{\mathcal O_\nu}(T_{\mathcal O_\nu}),
  \qquad
  \rho_A(T\mid Q)=\max_{\nu\in\mathcal M(A)}\rho_{\mathcal O_\nu}(T_{\mathcal O_\nu}\mid Q_{\mathcal O_\nu}).
\end{equation}
Here the valuation rings are those formed from the bounded real seminorms of $A$, and no others.
No purity of the maps $A\to\mathcal O_\nu$ is claimed.
\end{corollary}

\begin{proof}
Base change along $A\to\mathcal O_\nu$ gives the lower bounds on the left: each term on the right is at most the left side.

For the reverse bounds, let $\lambda\in\Delta(A)$ and put $\nu=\nu_\lambda$.
The character $\lambda$ extends to a character $\mu$ over its associated $\mathcal O_\nu$, by \cref{src:14.1:thm1}.
Then $\widehat\lambda(T)=\widehat\mu(T_{\mathcal O_\nu})$ and $\lambda(Q)=\mu(Q_{\mathcal O_\nu})$.
So the value $\widehat\lambda(T)$, or the relative ratio $\widehat\lambda(T)/\lambda(Q)$, is bounded by the corresponding rate over that valuation ring, by the lower bounds of \cref{src:14.1:lem2} applied over $\mathcal O_\nu$.
Now apply the formulas of \cref{src:14.1:lem2} for arbitrary targets over $A$.
They express the left sides of \eqref{eq:S03:ltg} as suprema over $\lambda$, and each term of these suprema has just been bounded by a term on the right of \eqref{eq:S03:ltg}.
For the relative cost the term one in the maximum of \eqref{eq:S03:dual-arb} is also bounded by every term on the right, since every relative cost is at least one.
This shows that the left sides are the suprema of the right sides.

Moreover a maximizing spectral character exists, by compactness of $\Delta(A)$ and continuity of the stabilized value or of the relative ratio.
For the ratio we use that the denominator, the value of the positive source, is at least one.
The space $\Delta(A)$ is not empty: the nonzero ring $A$ has a prime ideal and hence a trivial seminorm, and \cref{src:2.9} gives a character above it.
The valuation ring associated with a maximizing character attains the displayed maximum.
If the term one coming from the convention of positive copies dominates in \eqref{eq:S03:dual-arb}, every valuation ring already has cost at least one, and every one of them attains the maximum.
This argument avoids needing semicontinuity of the rates over the valuation rings themselves.

The same reasoning using \cref{src:14.1:cor1} gives both displayed formulas with $\widehat{\mathcal O}_\nu$ in place of $\mathcal O_\nu$.
\end{proof}

\subsubsection{The spectrum of matrices}

For tensors of order two, that is, for matrices, the extension theorem determines the spectrum completely.
The reason is that over a valuation ring a matrix is equivalent to a diagonal one, and a character is determined on diagonal matrices by its seminorm.
So there is one character for each seminorm, and it is the character constructed in \cref{src:2.9}.
The corollary also gives its value on a matrix over $A$ by a formula in the minors that does not mention the valuation ring.
For a matrix $M$ and sets $I$ of rows and $J$ of columns with the same number of elements, we write $M_{I,J}$ for the square submatrix with these rows and columns.

\begin{headline}
\begin{corollary}\label{src:14.1:cor3}
For tensors of order two the scalar map $\Delta(A)\to\mathcal M(A)$ of \cref{src:2.8} is a homeomorphism.
More explicitly, for a rectangular matrix $M$ over $A$ and $\nu\in\mathcal M(A)$ set
\[
  b_0(M,\nu)=1,\qquad b_j(M,\nu)=\max_{\abs I=\abs J=j}\nu(\det M_{I,J}),
\]
and put $s_j=b_j/b_{j-1}$ if $b_{j-1}>0$, and $s_j=0$ otherwise.
The unique stabilized spectral character inducing $\nu$ takes $M$ to $\sum_js_j(M,\nu)$, summing through the smaller matrix dimension.
In particular for every positive matrix source $Q$ and arbitrary target matrix $T$,
\begin{equation}\label{eq:S03:matrix}
  \rho_A(T\mid Q)=\max\Bigl(1,\ \max_{\nu\in\mathcal M(A)}\frac{\sum_js_j(T,\nu)}{\sum_js_j(Q,\nu)}\Bigr).
\end{equation}
\end{corollary}
\end{headline}

\begin{proof}
Let $\lambda$ be a character of matrices over $A$ with $\nu_\lambda=\nu$, and extend it to a character $\mu$ over $\mathcal O_\nu$ by \cref{src:14.1:thm1}.
Every finite matrix over $\mathcal O_\nu$ has a finite Smith diagonalization, by the elementary procedure with a pivot of maximal norm in the proof of \cref{src:2.9}.
A matrix and its diagonal form are restrictions of each other, by invertible row and column maps.
Invariance under such maps and stabilization show that the value of $\widehat\mu$ on the matrix is the sum of the norms of the diagonal entries, since the diagonal form is a direct sum of scalar tensors with zero padding.
So $\mu$ is determined by $\nu$.
There is therefore at most one character over $A$ inducing $\nu$.
There is at least one by \cref{src:2.9}.
The scalar map is continuous, and the compactness and Hausdorff property from \cref{src:2.8} upgrade the bijection to a homeomorphism.

For the explicit formula, let $M$ be a matrix over $A$ and let $d_1,d_2,\dots$ be the diagonal entries of a Smith form of its image over $\mathcal O_\nu$, with decreasing norms.
The ideals generated by the minors of a given size are unchanged by invertible row and column operations, by the Cauchy--Binet formula.
Indeed each minor of a product $PMQ$ is a combination of minors of $M$ of the same size, with coefficients that are products of minors of $P$ and $Q$, and the same holds in the other direction when $P$ and $Q$ are invertible.
So the largest norm of a minor of size $j$ is the same for the matrix and for its diagonal form.
For the matrix this largest norm is $b_j(M,\nu)$, because $\nu(a)$ is the norm of the image of $a$ in $\mathcal O_\nu$.
On the diagonal matrix the largest norms of minors are the products of the $j$ largest norms of diagonal entries, $b_j=\abs{d_1}\cdots\abs{d_j}$.
Thus the indicated consecutive ratios recover those norms, $s_j=\abs{d_j}$, including the zeros: if $b_{j-1}=0$ then $d_j=0$.
The value of the character at $M$ is therefore $\sum_js_j(M,\nu)$.

The relative formula \eqref{eq:S03:matrix} follows from the formula of \cref{src:14.1:lem2} for arbitrary targets.
The denominator is at least one since the source is positive, and the maximum exists by compactness and continuity of the character ratio.
\end{proof}

\subsection{Ranks at finite precision over a real valuation ring}
\label{sec:src:14.2}

\Cref{src:2.13} expressed the asymptotic rank over a discrete valuation ring through the fraction field and through ranks modulo $\pi^{\lceil\alpha n\rceil}$.
It also extends to real valuation rings that are not discrete and to relative comparison, without requiring that a precision ideal be principal.
The setting is a field $K$ with a multiplicative non-archimedean norm $\abs{\,\cdot\,}$ that has real values and is nontrivial, meaning that some nonzero element has norm different from one.
Its valuation ring is $\mathcal O=\{a\in K:\abs a\le1\}$.
In place of the ideals generated by powers of a uniformizer we use the ideals
\[
  I_t=\{a\in\mathcal O:\abs a\le e^{-t}\},\qquad t>0 ,
\]
which need not be principal.
Each $I_t$ is a proper ideal, so the quotient $\mathcal O/I_t$ is a nonzero ring and copy costs over it are defined.
For a discrete valuation ring whose uniformizer has norm $e^{-1}$, the ideal $I_t$ is generated by $\pi^{\lceil t\rceil}$, and $I_{\alpha n}$ is the ideal used in \eqref{eq:src:2.7}.
With \cref{src:14.1:lem2} at hand the target may be arbitrary.

\begin{theorem}\label{src:14.2:thm1}
Let $\mathcal O=\{a\in K:\abs a\le1\}$ be a valuation ring in a field for a nontrivial real multiplicative non-archimedean norm, and set $I_t=\{a\in\mathcal O:\abs a\le e^{-t}\}$ for $t>0$.
For a positive source $Q$ and arbitrary target $T$ over $\mathcal O$ write
\begin{equation}\label{eq:S03:Lalpha}
  L_\alpha(T\mid Q)=\liminf_{n\to\infty}c_{\mathcal O/I_{\alpha n}}(n;T\mid Q)^{1/n},\qquad\alpha>0 .
\end{equation}
Then
\begin{equation}\label{eq:S03:precision}
  \rho_{\mathcal O}(T\mid Q)=\max\Bigl\{\rho_K(T_K\mid Q_K),\ \sup_{\alpha>0}L_\alpha(T\mid Q)\Bigr\}.
\end{equation}
For ordinary rank one has the corresponding formula with ordinary ranks and their rates, including zero rank for the zero tensor:
\begin{equation}\label{eq:S03:precision-rank}
  \tR_{\mathcal O}(T)=\max\Bigl\{\tR_K(T_K),\ \sup_{\alpha>0}\,\liminf_{n\to\infty}R_{\mathcal O/I_{\alpha n}}(T^{\otimes n})^{1/n}\Bigr\}.
\end{equation}
\end{theorem}

The proof follows that of \cref{src:2.13}, with two changes.
Over a discrete valuation ring the seminorms were listed in \cref{src:2.6:lem1}, and here we must first find the seminorms of $\mathcal O$.
They are the trivial seminorm of the residue field and the powers $\abs{\,\cdot\,}^c$ of the given norm with $c\ge0$.
The second change concerns the error term.
There is no uniformizer by which it could be divided, so we bound its character value coordinate by coordinate.

\begin{proof}
First describe the possible bounded real seminorms $\nu$ on $\mathcal O$.
The only prime ideals of $\mathcal O$ are zero and the maximal ideal.
Indeed, for nonzero nonunits $a,b$, some power of $a$ is a multiple of $b$ by the real valuation inequality: $\abs a<1$ and $\abs b>0$ give $\abs a^n\le\abs b$ for large $n$, so that $a^n/b\in\mathcal O$.
A prime containing one nonzero nonunit therefore contains all nonunits.
The kernel of $\nu$, which we also call its support, is one of these two primes.
If the support of $\nu$ is maximal, $\nu$ is the trivial seminorm of the residue field: it vanishes on the nonunits, and it is one on the units, since a unit and its inverse have values at most one and product one.
If the support is zero, $\nu$ extends to $K$ by division and sends every unit of $\mathcal O$ to one.
So it depends only on the original additive value $v(a)=-\log\abs a$.
The map $v(a)\mapsto-\log\nu(a)$ is a nondecreasing additive function on the subgroup $v(K^\times)\subset\R$.
It is additive because $\nu$ is multiplicative.
Comparability follows from divisibility in the valuation ring: if $v(a)\le v(b)$ then $b/a\in\mathcal O$, so $\nu(b)\le\nu(a)$.
Every such function $\varphi$ on a nonzero subgroup of the real line is a nonnegative scalar multiple of the inclusion.
Indeed fix a positive element $g_0$ of the subgroup and compare integer multiples of it with integer multiples of any other element $g$.
If $p\,g_0\le q\,g$ for integers $p$ and $q>0$, then $p\,\varphi(g_0)\le q\,\varphi(g)$, and likewise for the reverse inequalities.
The density of the rational numbers gives upper and lower rational bounds on the ratio $g/g_0$, and we conclude that $\varphi(g)=(\varphi(g_0)/g_0)\,g$.
Thus $\nu=\abs{\,\cdot\,}^c$ on nonzero elements for some $c\ge0$.
The case $c=0$ is the trivial norm on the fraction field.

Base change gives the lower bound by the right side in the theorem.
A restriction over $\mathcal O$ gives one over $K$ and one over every quotient $\mathcal O/I_t$, so $\rho_K(T_K\mid Q_K)\le\rho_{\mathcal O}(T\mid Q)$ and $c_{\mathcal O/I_{\alpha n}}(n;T\mid Q)\le c_{\mathcal O}(n;T\mid Q)$ for all $n$.

For the upper bound fix a spectral character $\lambda$ on $\mathcal O$.
If its scalar norm is trivial on the fraction field, \cref{src:14.1:thm1} identifies it with the restriction of a character over a field, since the associated valuation ring is the field $K$.
So its relative ratio $\widehat\lambda(T)/\lambda(Q)$ is bounded by the cost over the fraction field, by \cref{src:14.1:lem2} over $K$.

Otherwise take $\alpha>0$ temporarily arbitrary.
Take a restriction of $T^{\otimes n}$ from $c_{\mathcal O/I_{\alpha n}}(n;T\mid Q)$ copies of $Q^{\otimes n}$ modulo $I_{\alpha n}$, and lift the entries of its leg maps to $\mathcal O$.
Writing the sum of the images of the copies under the lifted maps as $S_n$, this gives
\[
  T^{\otimes n}=S_n+E_n ,
\]
where every coefficient of $E_n$ is in $I_{\alpha n}$.
If the scalar support of the character is maximal, $\widehat\lambda(E_n)=0$ by the coordinate bound \eqref{eq:S02:coord-bound}.
For the scalar norm $\abs{\,\cdot\,}^c$ with $c>0$, the same coordinate expansion gives instead
\[
  \widehat\lambda(E_n)\le D_0^n\,e^{-c\alpha n},
\]
where $D_0$ is the product of the original target leg dimensions.
No uniformizer or generator of the precision ideal is needed.
Thus, by subadditivity and since $S_n$ is a restriction of the copies of $Q^{\otimes n}$ over $\mathcal O$,
\[
  \widehat\lambda(T)^n\le c_{\mathcal O/I_{\alpha n}}(n;T\mid Q)\,\lambda(Q)^n+D_0^n\,e^{-c\alpha n}
\]
in the second case, with the error term zero in the residue case.
Divide by $\lambda(Q)^n\ge1$, and choose $\alpha$ with $D_0e^{-c\alpha}<1$ when needed.
Along a subsequence attaining the liminf in \eqref{eq:S03:Lalpha}, take $n$th roots.
The sequence of copy costs has every term at least one, so the error term, which is less than one, cannot enlarge the bound, and we obtain
\[
  \frac{\widehat\lambda(T)}{\lambda(Q)}\le L_\alpha(T\mid Q).
\]
Taking the supremum over the characters in the relative spectral formula \eqref{eq:S03:dual-arb} proves \eqref{eq:S03:precision}.
The term one in that formula is at most $\rho_K(T_K\mid Q_K)$.
No liminf has been interchanged with a supremum.

For ordinary rank take $Q=\one$.
If $T=0$ the conclusion is immediate.
Otherwise $\mathcal O$ is a domain, no power of $T$ vanishes over $K$, and the asymptotic rank over the fraction field is at least one.
Copy costs from the unit are the corresponding ordinary ranks, except when a power vanishes modulo $I_{\alpha n}$, in which case the copy cost is one.
Replacing each liminf of copy costs by the liminf of the ordinary ranks changes it only by taking the maximum with one, and this maximum is absorbed by the bound from the fraction field.
On the left side, $\rho_{\mathcal O}(T\mid\one)=\tR_{\mathcal O}(T)$ and $\rho_K(T_K\mid\one)=\tR_K(T_K)$ because $T$ is not tensor-nilpotent.
This gives the asserted formula \eqref{eq:S03:precision-rank} for ordinary rank.
\end{proof}

\section{Rank bounds over a ring from rank bounds over fields}
\label{sec:src:3}

Let $T$ be a tensor over a ring $A$.
Every prime ideal $\mathfrak p$ of $A$ gives a field, the residue field $\kappa(\mathfrak p)=\Frac(A/\mathfrak p)$, and a tensor over that field, the image of $T$.
A decomposition of $T^{\otimes n}$ over $A$ maps to a decomposition over $\kappa(\mathfrak p)$ with the same number of terms.
So the asymptotic rank of $T$ over $A$ is at least the asymptotic rank of its image over each residue field.
This section is about the opposite direction.
We ask when upper bounds on the asymptotic rank over the residue fields give an upper bound over $A$ itself.

The opposite direction is hard because a decomposition over a field uses more than the ring offers.
Over the fraction field of a domain the vectors of a decomposition have denominators.
Over the residue field of a local ring a decomposition is a decomposition modulo the maximal ideal only, and lifting it to the ring leaves an error whose entries lie in the maximal ideal.
\Cref{src:2.12} shows that something can be lost on the way.
It gives two diagonal tensors over a discrete valuation ring whose relative cost is one over the fraction field and over the residue field, and larger than one over the ring.
So the residue fields cannot replace the ring without an argument.

The section gives five such arguments.
Firstly, asymptotic rank is local: over $A$ it is the largest of the asymptotic ranks over the local rings $A_{\mathfrak m}$ at the maximal ideals (\cref{src:3.1}).
Secondly, it does not see nilpotent elements: dividing $A$ by an ideal that consists of nilpotent elements changes nothing (\cref{src:3.2}).
These two facts settle the question for every ring that contains a field and for every ring in which some positive integer is zero (\cref{src:3.3}).
Thirdly, a decomposition that depends on an auxiliary variable $t$, with denominators that are polynomials in $t$ whose coefficients generate the unit ideal, gives decompositions of all powers over $A$ at a polynomial extra cost (\cref{src:3.4}).
Fourthly, if $s^{a_n}T^{\otimes n}$ has a cheap decomposition for a fixed element $s$ and exponents $a_n=o(n)$, and $T$ is cheap modulo $s$, then $T$ is cheap (\cref{src:3.5}).
Fifthly, for a tensor that comes with a parameterization over $\Z$, the integer denominators forced by the parameterization are bounded by one fixed integer, provided the parameterized family behaves well modulo every prime (\cref{src:3.9}).
The fourth tool then removes that integer.

The last subsection applies the tools to formats for which the equations of the tensors of bounded rank are known in every characteristic.
For matrices, and for tensors of format $2\times m\times n$, the asymptotic rank over an arbitrary commutative ring is the largest rank of a flattening over a residue field (\cref{src:3.11,src:3.12}).
\Cref{sec:src:14.3} gives a geometric condition under which the fifth tool applies, and \cref{sec:src:4} uses all five tools for the multiplication tensors of finite free algebras.

We keep the conventions of \cref{sec:src:2.1}.
The ring $A$ is commutative, has a unit and is not the zero ring, and tensors have a fixed order $m\ge 2$ and are elements of tensor products of finite free modules; we say finite tensor when we want to recall this.
As there, $R_A(T)$ is the rank, $T^{\otimes n}$ the Kronecker power taken leg by leg, $\tR_A(T)$ the asymptotic rank, and $T\preceq_A Q$ means that $T$ is obtained from $Q$ by applying an $A$-linear map to each leg.
For a positive $Q$, the number $c_A(n;T\mid Q)\ge 1$ is the least positive number of copies of $Q^{\otimes n}$ whose direct sum restricts to $T^{\otimes n}$, and the relative cost $\rho_A(T\mid Q)$ of \eqref{eq:src:2.1} is the limit of $c_A(n;T\mid Q)^{1/n}$.
Both $\tR_A(T)$ and $\rho_A(T\mid Q)$ are infima over $n$ as well as limits, because ranks and numbers of copies are submultiplicative in $n$.
We call $T$ tensor-nilpotent if one of its powers is zero; its asymptotic rank is then zero.
If no power is zero, all the ranks $R_A(T^{\otimes n})$ are at least one, so an asymptotic rank is either $0$ or at least $1$.

For a ring map $A\to B$ we write $T_B$ for the image of $T$ over $B$, and we call the passage from $A$ to $B$ base change.
Base change maps decompositions to decompositions and restrictions to restrictions.
Hence $R_B(T_B)\le R_A(T)$, $\tR_B(T_B)\le\tR_A(T)$ and $\rho_B(T_B\mid Q_B)\le\rho_A(T\mid Q)$.
For a prime ideal $\mathfrak p$ we write $T_{\mathfrak p}$ both for the image of $T$ over the local ring $A_{\mathfrak p}$ and for its image over the residue field $\kappa(\mathfrak p)$; the subscript of the rank symbol says which ring is meant.
The geometric fiber of $T$ at $\mathfrak p$ is the image of $T$ over an algebraic closure of $\kappa(\mathfrak p)$.
A field extension is a pure extension, so by \cref{src:2.4} the geometric fiber has the same asymptotic rank as $T_{\mathfrak p}$ has over $\kappa(\mathfrak p)$.

\subsection{Localization and nilpotent elements}
\label{sec:src:3.1}

A decomposition over the local ring $A_{\mathfrak m}$ at a maximal ideal $\mathfrak m$ has finitely many entries, and each entry is a fraction whose denominator lies outside $\mathfrak m$.
So the decomposition is already defined after inverting a single element $s\notin\mathfrak m$, and it is valid on the open set of maximal ideals that do not contain $s$.
Finitely many such open sets cover all maximal ideals.
The first theorem glues the local decompositions with a partition of unity.
The gluing multiplies the number of terms by a constant that does not depend on the power, and a constant does not change the asymptotic rank.
The theorem also bounds every single power, which we use later.

\begin{theorem}\label{src:3.1}
Let $A$ be a nonzero commutative unital ring and let $T$ be a finite tensor over $A$.
Then
\begin{equation}\label{eq:src:3.1}
\tR_A(T)=\max_{\mathfrak m\in\operatorname{MaxSpec}A}\tR_{A_{\mathfrak m}}(T_{\mathfrak m}).
\end{equation}
The analogous maximum formula holds for the relative cost when $Q$ is positive:
\[
\rho_A(T\mid Q)=\max_{\mathfrak m\in\operatorname{MaxSpec}A}\rho_{A_{\mathfrak m}}(T_{\mathfrak m}\mid Q_{\mathfrak m}).
\]
For every $\eta>\max_{\mathfrak m}\tR_{A_{\mathfrak m}}(T_{\mathfrak m})$ with $\eta\ge 1$, there is a constant $C$ such that $R_A(T^{\otimes n})\le C\eta^n$ for all $n$.
If the maximum in \eqref{eq:src:3.1} is zero, then $T$ is tensor-nilpotent.
\end{theorem}

\begin{proof}
Write $\sigma$ for the supremum of $\tR_{A_{\mathfrak m}}(T_{\mathfrak m})$ over all maximal ideals $\mathfrak m$.
Base change from $A$ to $A_{\mathfrak m}$ gives $\tR_{A_{\mathfrak m}}(T_{\mathfrak m})\le\tR_A(T)$ for every $\mathfrak m$, so $\sigma\le\tR_A(T)$.
For the opposite inequality we turn a decomposition over a local ring into an identity over $A$ that holds up to a factor $s^{a}$ with $s$ outside the maximal ideal, and we combine finitely many such identities by writing $1$ as a combination of the factors.
The relative cost is treated in the same way in Step 6, and Step 7 shows that the suprema are attained.

\smallskip\noindent
Step 1: an identity over $A$ from a decomposition over a local ring.
Fix a real number $\eta>\sigma$ with $\eta\ge 1$, and fix a maximal ideal $\mathfrak m$.
Since $\tR_{A_{\mathfrak m}}(T_{\mathfrak m})$ is the infimum of the numbers $R_{A_{\mathfrak m}}(T_{\mathfrak m}^{\otimes k})^{1/k}$ and is smaller than $\eta$, there are a positive integer $k$ and a decomposition
\[
T_{\mathfrak m}^{\otimes k}=\sum_{i=1}^{b}x_{i1}\otimes\cdots\otimes x_{im}
\]
over $A_{\mathfrak m}$ with $b<\eta^k$.
The vectors $x_{ij}$ have finitely many entries, and each entry is a fraction with a denominator outside $\mathfrak m$.
Let $t\notin\mathfrak m$ be a common denominator, so that $x_{ij}=y_{ij}/t$ with vectors $y_{ij}$ over $A$.
The decomposition says that every entry of the tensor
\[
t^{m}\,T^{\otimes k}-\sum_{i=1}^{b}y_{i1}\otimes\cdots\otimes y_{im}
\]
becomes zero in $A_{\mathfrak m}$.
An element of $A$ becomes zero in $A_{\mathfrak m}$ when it is killed by an element outside $\mathfrak m$.
The tensor has finitely many entries, so one element $t'\notin\mathfrak m$ kills them all.
Put $s=tt'$ and $a=m$.
Then $s\notin\mathfrak m$, and over $A$ we have
\[
s^{a}\,T^{\otimes k}=\sum_{i=1}^{b}\bigl(t'^{\,m}y_{i1}\bigr)\otimes y_{i2}\otimes\cdots\otimes y_{im}.
\]
This is an identity over $A$ that expresses $s^{a}T^{\otimes k}$ as a sum of $b$ pure tensors.
We multiplied by $t'$ and never cancelled anything, so the argument is valid when $A$ has zero divisors.
If some power $T_{\mathfrak m}^{\otimes k}$ is zero we take $b=0$, and the identity reads $s^{a}T^{\otimes k}=0$.

\smallskip\noindent
Step 2: finitely many identities suffice.
Choose $s$, $k$, $a$ and $b$ as in Step 1 for every maximal ideal $\mathfrak m$.
The ideal generated by all the chosen elements $s$ is the unit ideal.
Otherwise it would be contained in a maximal ideal $\mathfrak m$, and it contains the element chosen for $\mathfrak m$, which lies outside $\mathfrak m$.
So $1$ is a combination of finitely many of the chosen elements.
We keep these and call them $s_1,\dots,s_q$, with the corresponding $k_i$, $a_i$, $b_i$.
Thus $b_i<\eta^{k_i}$, the elements $s_1,\dots,s_q$ generate the unit ideal, and $s_i^{a_i}T^{\otimes k_i}$ is a sum of $b_i$ pure tensors over $A$.

\smallskip\noindent
Step 3: all powers.
Let $n\ge 1$ and write $n=u_ik_i+v_i$ with $0\le v_i<k_i$.
The tensor power of order $u_i$ of the identity for $s_i$ expresses $s_i^{a_iu_i}T^{\otimes u_ik_i}$ as a sum of $b_i^{u_i}$ pure tensors.
The remainder $T^{\otimes v_i}$ is a sum of at most $R_A(T)^{v_i}$ pure tensors; for $v_i=0$ it is the scalar tensor $\one$, of rank one.
Taking the tensor product of the two decompositions gives
\[
R_A\bigl(s_i^{a_iu_i}\,T^{\otimes n}\bigr)\le b_i^{u_i}\,R_A(T)^{v_i}.
\]

\smallskip\noindent
Step 4: gluing.
The elements $s_i^{a_iu_i}$, $1\le i\le q$, still generate the unit ideal.
Indeed, a maximal ideal is prime, so if it contained all of them it would contain all the $s_i$.
Choose $c_1,\dots,c_q\in A$ with $\sum_i c_i s_i^{a_iu_i}=1$; they depend on $n$.
Then
\[
T^{\otimes n}=\sum_{i=1}^{q}c_i\,s_i^{a_iu_i}\,T^{\otimes n},
\]
and in the decomposition of $s_i^{a_iu_i}T^{\otimes n}$ from Step 3 we multiply one leg of every pure tensor by $c_i$.
Because $\eta\ge 1$ and $k_iu_i\le n$ we have $b_i^{u_i}\le\eta^{k_iu_i}\le\eta^{n}$.
Therefore
\[
R_A(T^{\otimes n})\le\sum_{i=1}^{q}b_i^{u_i}R_A(T)^{v_i}\le C\eta^{n},
\qquad C=q\cdot\max\bigl(1,R_A(T)\bigr)^{\max_i k_i}.
\]
The constant $C$ does not depend on $n$.
This is the bound on single powers claimed in the theorem.
Taking $n$-th roots gives $\tR_A(T)\le\eta$.

\smallskip\noindent
Step 5: conclusion for rank.
If $\sigma\ge 1$, we let $\eta$ decrease to $\sigma$ and obtain $\tR_A(T)\le\sigma$.
An asymptotic rank is either $0$ or at least $1$, so the remaining case is $\sigma=0$.
Then at every maximal ideal some power of $T_{\mathfrak m}$ is zero, and Steps 1 and 2 with all $b_i=0$ give elements $s_1,\dots,s_q$ generating the unit ideal with $s_i^{a_i}T^{\otimes k_i}=0$.
Take $n\ge\max_i k_i$.
Then $s_i^{a_i}T^{\otimes n}=\bigl(s_i^{a_i}T^{\otimes k_i}\bigr)\otimes T^{\otimes(n-k_i)}=0$ for every $i$.
The elements $s_i^{a_i}$ generate the unit ideal, so $T^{\otimes n}=0$.
Thus $T$ is tensor-nilpotent and $\tR_A(T)=0=\sigma$.

\smallskip\noindent
Step 6: relative cost.
Let $Q$ be positive and let $\sigma'$ be the supremum of $\rho_{A_{\mathfrak m}}(T_{\mathfrak m}\mid Q_{\mathfrak m})$ over all maximal ideals.
Base change gives $\sigma'\le\rho_A(T\mid Q)$, and $\sigma'\ge 1$ because a number of copies is at least one.
Fix $\eta>\sigma'$.
At a maximal ideal $\mathfrak m$ there are a positive integer $k$ and a restriction $T_{\mathfrak m}^{\otimes k}\preceq_{A_{\mathfrak m}}b\,Q_{\mathfrak m}^{\otimes k}$ with $b<\eta^{k}$.
It is given by linear maps on the legs of $b\,Q^{\otimes k}$ whose matrices have entries in $A_{\mathfrak m}$.
We clear the denominators of these matrices and kill the differences of the two sides as in Step 1, and we put the resulting scalar factor into one leg map.
This gives $s\notin\mathfrak m$ and $a\ge 0$ with
\[
s^{a}\,T^{\otimes k}\preceq_A b\,Q^{\otimes k}.
\]
Restrictions can be tensored, and this multiplies the numbers of copies.
Restrictions of two tensors of the same format from copies of the same source can be added, and this adds the numbers of copies: if $X\preceq_A c\,Q'$ and $Y\preceq_A c'Q'$ then $X+Y\preceq_A(c+c')Q'$.
The remainder $T^{\otimes v_i}$ is a restriction of $c_A(v_i;T\mid Q)$ copies of $Q^{\otimes v_i}$, a finite number because $Q$ is positive.
With $s_1,\dots,s_q$ chosen as in Step 2 and $n=u_ik_i+v_i$ we get
\[
s_i^{a_iu_i}\,T^{\otimes n}\preceq_A b_i^{u_i}\,c_A(v_i;T\mid Q)\,Q^{\otimes n}.
\]
The combination of Step 4 applies in the same way and shows $c_A(n;T\mid Q)\le C\eta^{n}$ with $C$ independent of $n$.
Hence $\rho_A(T\mid Q)\le\eta$, and letting $\eta$ decrease to $\sigma'$ gives $\rho_A(T\mid Q)\le\sigma'$.

\smallskip\noindent
Step 7: the suprema are attained.
We give the argument for rank; for relative cost it is the same.
Put $g(\mathfrak m)=\tR_{A_{\mathfrak m}}(T_{\mathfrak m})$.
This function is upper semicontinuous on $\operatorname{MaxSpec}A$ with the Zariski topology.
To see this, let $g(\mathfrak m)<c$ and choose $k$, $b<c^{k}$ and $s\notin\mathfrak m$ as in Step 1.
At every maximal ideal $\mathfrak m'$ that does not contain $s$, the element $s$ is a unit of $A_{\mathfrak m'}$, so $T_{\mathfrak m'}^{\otimes k}$ has rank at most $b$ and $g(\mathfrak m')\le b^{1/k}<c$.
So a strict bound obtained from a finite block persists on a principal open neighborhood, and the sets $F_c=\{\mathfrak m: g(\mathfrak m)\ge c\}$ are closed.
The space $\operatorname{MaxSpec}A$ is quasi-compact: the sets of maximal ideals not containing a given element form a basis of its topology, and by the argument of Step 2 a cover by such sets has a finite subcover.
The function $g$ is bounded by $R_A(T)$.
For $c<\sigma$ the closed sets $F_c$ are nonempty, and they decrease as $c$ grows, so any finitely many of them have a common point.
By quasi-compactness all of them have a common point $\mathfrak m_0$.
Then $g(\mathfrak m_0)\ge c$ for every $c<\sigma$, hence $g(\mathfrak m_0)=\sigma$, and the supremum is a maximum.
\end{proof}

The next two examples show what \eqref{eq:src:3.1} does not say.

\begin{example}\label{src:3.1:ex1}
The local rings in \eqref{eq:src:3.1} cannot be replaced by the residue fields $A/\mathfrak m$.
Take $A=\Z_{(p)}$, the integers localized at a prime $p$, and the scalar tensor $[p]$.
Its powers $[p]^{\otimes n}=[p^{n}]$ are nonzero of rank one, so $\tR_A([p])=1$.
The only maximal ideal is generated by $p$, and over the residue field $\F_p$ the tensor $[p]$ is zero.
\end{example}

\begin{example}\label{src:3.1:ex2}
The rank of a single tensor is not determined by its ranks over the local rings.
Let $A$ be a Dedekind domain with an invertible ideal $J$ that is not principal.
As a module, $J$ is projective of rank one, so it is a direct summand of a finite free module $A^{d}$.
Let $E$ be the idempotent $d\times d$ matrix that projects $A^{d}$ onto $J$, viewed as a tensor of order two.
Over every local ring $A_{\mathfrak m}$ the image of $E$ is free of rank one, so $E$ is a product of a column and a row there and has rank one.
Suppose that $E=uv^{t}$ over $A$ with vectors $u,v\in A^{d}$.
Then $E^{2}=E$ reads $(v^{t}u)\,uv^{t}=uv^{t}$, and since $E\ne 0$ and $A$ is a domain we get $v^{t}u=1$.
The image of $E$ is then $Au$, a free module of rank one.
This is a contradiction, because the image is $J$.
So $R_A(E)\ge 2$, while the rank over every local ring is one.
By \cref{src:3.1} the asymptotic rank of $E$ over $A$ is one.
An obstruction to factoring a single tensor over $A$ therefore need not change the exponential growth of the ranks of its powers.
\end{example}

The second reduction removes nilpotent elements.
An ideal $I$ is nil if every element of $I$ is nilpotent.
A nil ideal need not be nilpotent as an ideal: there may be no single $N$ with $I^{N}=0$.
The lemma below says that dividing by a nil ideal changes neither the asymptotic rank nor the relative cost.
The reason is that a tensor has finitely many entries, and finitely many nilpotent elements do generate a nilpotent ideal.
We write $\overline T$ for the image of $T$ over a quotient of $A$.

\begin{lemma}\label{src:3.2}
Let $I\subset A$ be a nil ideal, not necessarily a nilpotent ideal.
Then both $\tR_A(T)$ and the relative cost from a positive source are unchanged by passage to $A/I$:
for every finite tensor $T$ and every positive $Q$ over $A$,
\[
\tR_A(T)=\tR_{A/I}(\overline T),\qquad \rho_A(T\mid Q)=\rho_{A/I}(\overline T\mid\overline Q).
\]
\end{lemma}

\begin{proof}
Base change from $A$ to $A/I$ gives the inequalities $\tR_{A/I}(\overline T)\le\tR_A(T)$ and $\rho_{A/I}(\overline T\mid\overline Q)\le\rho_A(T\mid Q)$.
We prove the reverse inequalities.

Fix a block size $k\ge 1$, put $W=T^{\otimes k}$ and $b=R_{A/I}(\overline W)$.
Take a decomposition of $\overline W$ into $b$ pure tensors over $A/I$ and lift every vector of it to $A$.
The lifted pure tensors add up to a tensor $B$ over $A$ with $R_A(B)\le b$, and
\[
W=B+E,
\]
where the finitely many entries of $E$ lie in $I$.
Call these entries $u_1,\dots,u_q$ and let $J$ be the ideal they generate.
Each $u_i$ is nilpotent, say $u_i^{d_i}=0$.
Then
\[
J^{L}=0\qquad\text{for } L=1+\sum_{i}(d_i-1),
\]
because a product of $L$ of the generators contains some $u_i$ at least $d_i$ times.

Expand $W^{\otimes n}=(B+E)^{\otimes n}$ into $2^{n}$ terms; each term has $B$ in some of the $n$ positions and $E$ in the others.
The entries of a term with $E$ in $j$ positions lie in $J^{j}$.
So only the terms with fewer than $L$ error factors survive.
There are $\binom nj$ terms with $j$ error factors, and each has rank at most $b^{n-j}R_A(E)^{j}$.
For $b\ge 1$ the total rank is therefore at most
\[
\sum_{j<L}\binom nj\,b^{n-j}R_A(E)^{j}=b^{n}\poly(n),
\]
where the polynomial depends on $L$ and $R_A(E)$, which are fixed.
If $b=0$ we may take $B=0$; then $W=E$ and $W^{\otimes L}=0$, so $T$ is tensor-nilpotent and $\tR_A(T)=0$.
In both cases, taking roots of order $kn$ and letting $n$ tend to infinity gives
\[
\tR_A(T)\le b^{1/k}=R_{A/I}\bigl(\overline T^{\otimes k}\bigr)^{1/k}.
\]
The infimum over the block size $k$ is $\tR_{A/I}(\overline T)$.
This proves the assertion about rank.

For the relative cost we lift leg maps where we lifted pure tensors before.
Let $b=c_{A/I}(k;\overline T\mid\overline Q)$, lift the matrices of the leg maps of a restriction $\overline W\preceq_{A/I}b\,\overline Q^{\otimes k}$ to $A$, and apply the lifted maps to $b\,Q^{\otimes k}$.
The result is a tensor $B\preceq_A b\,Q^{\otimes k}$ with $W=B+E$ and the entries of $E$ in $I$.
Since $Q^{\otimes k}$ is positive, the error $E$ is a restriction of some finite number $e$ of copies of $Q^{\otimes k}$.
A term of the expansion of $W^{\otimes n}$ with $j$ error factors is then a restriction of $b^{n-j}e^{j}$ copies of $Q^{\otimes kn}$, and the terms with $j\ge L$ vanish as before.
Adding the surviving terms gives $c_A(kn;T\mid Q)\le\sum_{j<L}\binom nj b^{n-j}e^{j}=b^{n}\poly(n)$.
Taking roots and then the infimum over $k$ gives $\rho_A(T\mid Q)\le\rho_{A/I}(\overline T\mid\overline Q)$.
\end{proof}

A ring is called zero-dimensional if every prime ideal is maximal.
For such rings the theorem and the lemma combine into a formula in terms of residue fields.

\begin{corollary}\label{src:3.1:cor1}
Let $A$ be a nonzero ring in which every prime ideal is maximal.
Then every localization of $A$ at a maximal ideal has nil maximal ideal.
Consequently
\[
\tR_A(T)=\max_{\mathfrak m\in\operatorname{MaxSpec}A}\tR_{A/\mathfrak m}(T_{\mathfrak m}),
\]
where $T_{\mathfrak m}$ now denotes the image of $T$ over the residue field $A/\mathfrak m$, and the same formula holds for the relative cost from a positive source.
\end{corollary}

\begin{proof}
The prime ideals of $A_{\mathfrak m}$ correspond to the prime ideals of $A$ contained in $\mathfrak m$.
These are maximal, so $\mathfrak m$ is the only one.
The nilradical of a ring is the intersection of its prime ideals.
Hence the maximal ideal of $A_{\mathfrak m}$ is its nilradical, a nil ideal.
By \cref{src:3.2} the asymptotic rank and the relative cost over $A_{\mathfrak m}$ equal those over the residue field $A/\mathfrak m$.
Now apply \cref{src:3.1}.
\end{proof}

When $A$ contains a field, or when some positive integer is zero in $A$, the two reductions answer the question of this section completely.
The asymptotic rank over $A$ is the largest asymptotic rank over a residue field, and the minimal primes are enough.
The theorem does not cover rings such as $\Z$, where residue fields of different characteristics occur together; these are the subject of the rest of the section.
We write $\operatorname{MinSpec}A$ for the set of minimal prime ideals of $A$, and we say that $A$ has finite characteristic if some positive integer is zero in $A$.

\begin{headline}
\begin{theorem}\label{src:3.3}
Let $A$ be a nonzero algebra over a field or a nonzero ring of finite characteristic.
Then
\begin{equation}\label{eq:src:3.2}
\tR_A(T)=\max_{\mathfrak p\in\Spec A}\tR_{\kappa(\mathfrak p)}(T_{\mathfrak p})
=\max_{\mathfrak q\in\operatorname{MinSpec}A}\tR_{\kappa(\mathfrak q)}(T_{\mathfrak q}).
\end{equation}
Here $\kappa(\mathfrak p)=\Frac(A/\mathfrak p)$.
Neither finite generation nor Noetherianity is required.
\end{theorem}
\end{headline}

\begin{proof}
The idea is to embed $A$, after dividing by its nilpotent elements, into the product $B$ of all its residue fields.
Every prime ideal of $B$ is maximal, so \cref{src:3.1:cor1} applies to $B$.
The embedding does not change the asymptotic rank, because it has a left inverse that is linear over the ground field.

\smallskip\noindent
Algebras over a field.
Let $A$ be an algebra over a field $K$.
The nilradical of $A$ is a nil ideal, and $A$ and its quotient by the nilradical have the same prime ideals and the same residue fields.
By \cref{src:3.2} we may therefore assume that $A$ is reduced.
Consider the ring map
\[
A\longrightarrow B=\prod_{\mathfrak p\in\Spec A}\kappa(\mathfrak p).
\]
It is injective, because the intersection of all prime ideals of the reduced ring $A$ is zero.
An injective map of vector spaces over $K$ has a $K$-linear left inverse.
So $A$ is a direct summand of $B$ as an abelian group, and the inclusion is pure as an inclusion of abelian groups.
By \cref{src:2.5},
\[
\tR_A(T)=\tR_B(T_B).
\]
The ring $B$ is absolutely flat: for $x\in B$ let $y$ have the inverse of $x$ in the coordinates where $x$ is nonzero and zero elsewhere; then $x^{2}y=x$.
In a quotient of $B$ by a prime ideal this relation shows that every element is zero or invertible.
Thus every such quotient is a field, every prime ideal of $B$ is maximal, and \cref{src:3.1:cor1} gives
\[
\tR_B(T_B)=\max_{\mathfrak n\in\operatorname{MaxSpec}B}\tR_{B/\mathfrak n}(T_{B/\mathfrak n}).
\]
The maximum is over all maximal ideals $\mathfrak n$ of $B$, and these include many ideals other than the kernels of the coordinate projections (see \cref{src:3.1:rem1}).
For each $\mathfrak n$ the composite $A\to B\to B/\mathfrak n$ maps to a field, so its kernel is a prime ideal $\mathfrak p$ of $A$, and it induces an embedding of $\kappa(\mathfrak p)$ into the field $B/\mathfrak n$.
A field extension preserves the asymptotic rank, again by \cref{src:2.5}.
So $\tR_{B/\mathfrak n}(T_{B/\mathfrak n})=\tR_{\kappa(\mathfrak p)}(T_{\mathfrak p})$, and
\[
\tR_A(T)=\tR_{\kappa(\mathfrak p)}(T_{\mathfrak p})
\]
for the prime $\mathfrak p$ that belongs to a maximal ideal $\mathfrak n$ at which the maximum is attained.
Base change gives $\tR_{\kappa(\mathfrak p')}(T_{\mathfrak p'})\le\tR_A(T)$ for every prime $\mathfrak p'$.
This proves the first equality in \eqref{eq:src:3.2}, and the maximum is attained.

For the second equality, let $\mathfrak p$ be a prime at which the maximum is attained and let $\mathfrak q\subset\mathfrak p$ be a minimal prime.
The inclusion of $A/\mathfrak q$ into its fraction field $\kappa(\mathfrak q)$ is an injection of algebras over $K$, so it is pure as an inclusion of abelian groups, and $\tR_{A/\mathfrak q}(T)=\tR_{\kappa(\mathfrak q)}(T_{\mathfrak q})$ by \cref{src:2.5}.
The field $\kappa(\mathfrak p)$ receives a map from $A/\mathfrak q$, so base change gives $\tR_{\kappa(\mathfrak p)}(T_{\mathfrak p})\le\tR_{A/\mathfrak q}(T)$.
Hence the minimal prime $\mathfrak q$ attains the maximum as well.

\smallskip\noindent
Rings of finite characteristic.
Let $A$ have characteristic $c\ge 2$, and let $c=p_1^{a_1}\cdots p_h^{a_h}$ with distinct primes $p_i$.
By the Chinese remainder theorem $A$ is the product of the rings $A_i=A/p_i^{a_i}A$.
A finite product of rings has asymptotic rank the maximum of the asymptotic ranks of the components.
Indeed, a vector over the product is a tuple of vectors over the components, so for each power we can pad decompositions over the components with zero terms up to the largest of the finitely many ranks and combine them coordinate by coordinate; this shows that the rank over the product is the maximum of the ranks over the components.
In $A_i$ the prime $p_i$ is nilpotent, so modulo its nilradical $A_i$ is an algebra over $\F_{p_i}$.
The case of algebras over a field and \cref{src:3.2} give \eqref{eq:src:3.2} for each $A_i$.
The spectrum of $A$ is the disjoint union of the spectra of the $A_i$, with the same residue fields and the same minimal primes, so \eqref{eq:src:3.2} holds for $A$.
\end{proof}

\begin{remark}\label{src:3.1:rem1}
The proof does not exchange an infimum over powers with a supremum over infinitely many primes.
Such an exchange is not allowed in general.
For instance, in the ring
\[
\prod_{i\ge 2}\F_p[e_i]/(e_i^{\,i})
\]
the element $(e_i)_i$ has no vanishing power, so the scalar tensor with this entry has asymptotic rank one.
In each coordinate it is nilpotent, so over each coordinate ring its asymptotic rank is zero.
The ring is an algebra over $\F_p$, and \eqref{eq:src:3.2} holds for it: there is a prime ideal that does not contain $(e_i)_i$, and it is not the kernel of the map to the residue field of a coordinate.
It is the primes of the product that do not come from coordinates that make the formula work.
\end{remark}

\subsection{Coefficient extraction}
\label{sec:src:3.2}

In \cref{sec:src:4.5} we build decompositions whose vectors depend on an auxiliary variable $t$.
The variable stands in for interpolation points that a small ring does not have.
The price is a denominator: the decomposition expresses $P(t)\,T$ for some polynomial $P$, and we want $T$.
This subsection shows that the denominator costs only a polynomial factor when the coefficients of $P$ generate the unit ideal, and it gives the resulting decompositions over $A$ explicitly.
We will use the same extraction to write down explicit multiplication algorithms over the integers.

\begin{definition}\label{src:3.2:def1}
A polynomial over $A$ is primitive if its coefficients generate the unit ideal of $A$.
We write $A[t]_{\mathrm{prim}}$ for the localization of $A[t]$ at the set of primitive polynomials.
\end{definition}

A polynomial is primitive if and only if it is nonzero modulo every maximal ideal of $A$.
For a maximal ideal $\mathfrak m$ the ring $(A/\mathfrak m)[t]$ is a domain, so a product of primitive polynomials is primitive.
The primitive polynomials are therefore closed under multiplication, and the localization makes sense.
Over $\Z$ a polynomial is primitive when the greatest common divisor of its coefficients is one; for example $2t+3$ is primitive and $2t+4$ is not.

Primitive denominators can be removed for the following reason.
If the coefficients $p_e$ of $P$ generate the unit ideal, there are weights $w_e\in A$ with $\sum_e w_ep_e=1$.
Write $[t^{e}]f$ for the coefficient of $t^{e}$ in a polynomial $f$.
The $A$-linear map $\pi(f)=\sum_e w_e[t^{e}]f$ sends $P$ to $1$, so applying $\pi$ to every entry of $P(t)\,T$ returns $T$ when the entries of $T$ do not involve $t$.
The work is to apply $\pi$ to a sum of pure tensors and keep a sum of pure tensors.
We call a tensor constant if its entries lie in $A$.

\begin{proposition}\label{src:3.4}
Suppose a constant tensor $T$ over $A$ has a decomposition of rank $b$ over $A[t]_{\mathrm{prim}}$.
Clear denominators to an identity
\[
P(t)\,T=\sum_{i=1}^{b}U_{i1}(t)\otimes\cdots\otimes U_{im}(t),\qquad P\ \text{primitive},
\]
in which the $U_{ij}(t)$ are vectors with entries in $A[t]$.
Let $D_j$ bound the degrees of the vectors in leg $j$.
Then for every $n\ge 1$ there is a decomposition over $A$ with
\begin{equation}\label{eq:src:3.3}
R_A(T^{\otimes n})\le b^{n}\prod_{j=1}^{m-1}(nD_j+1).
\end{equation}
For $A=\Z$ this decomposition is constructed explicitly from the given polynomial identity with the Euclidean algorithm.
\end{proposition}

In particular $\tR_A(T)\le b$.

\begin{proof}
We begin with the identity of the statement.
A decomposition of $T$ over $A[t]_{\mathrm{prim}}$ has vectors whose entries are fractions with primitive denominators.
Taking a common denominator $G$ and multiplying by $G^{m}$ gives an equality between $G^{m}T$ and a sum of $b$ pure tensors with entries in $A[t]$, valid in $A[t]_{\mathrm{prim}}$.
If the two sides differ in $A[t]$, the finitely many entries of the difference are killed by one primitive polynomial.
We multiply the equality by this polynomial and absorb it into the vectors of one leg.
The result is the identity of the statement, valid in $A[t]$, with a primitive $P$.

Fix $n\ge 1$.
The polynomial $P^{n}$ is primitive.
Write $P^{n}=\sum_e p_et^{e}$ and choose $w_e\in A$ with $\sum_e w_ep_e=1$; we put $w_e=0$ for exponents $e$ outside the range of the sum.
Let $\pi(f)=\sum_e w_e[t^{e}]f$, applied to tensors entry by entry.
The $n$-th tensor power of the identity is
\[
P(t)^{n}\,T^{\otimes n}=\sum_{\mathbf i\in\{1,\dots,b\}^{n}}V_{\mathbf i,1}(t)\otimes\cdots\otimes V_{\mathbf i,m}(t),
\qquad V_{\mathbf i,j}(t)=U_{i_1j}(t)\otimes\cdots\otimes U_{i_nj}(t).
\]
There is one summand for each word $\mathbf i=(i_1,\dots,i_n)$.
An entry of $V_{\mathbf i,j}(t)$ is a product of $n$ entries of vectors of leg $j$, so it has degree at most $nD_j$.

We apply $\pi$ to both sides.
On the left the entries of $T^{\otimes n}$ are constants, so
\[
\pi\bigl(P^{n}\,T^{\otimes n}\bigr)=\Bigl(\sum_e w_ep_e\Bigr)T^{\otimes n}=T^{\otimes n}.
\]
On the right fix a word and drop it from the notation.
Expand the first $m-1$ vectors into powers of $t$,
\[
V_j(t)=\sum_{d=0}^{nD_j}t^{d}\,V_{j,d}\qquad(1\le j\le m-1),
\]
with constant vectors $V_{j,d}$.
Then
\[
V_1(t)\otimes\cdots\otimes V_m(t)=\sum_{d_1,\dots,d_{m-1}}V_{1,d_1}\otimes\cdots\otimes V_{m-1,d_{m-1}}\otimes t^{a}\,V_m(t),
\qquad a=d_1+\cdots+d_{m-1}.
\]
The first $m-1$ factors of each term are constant, so $\pi$ acts on the last factor only, and
\[
\pi\bigl(t^{a}\,V_m(t)\bigr)=\sum_{j}w_{a+j}\,[t^{j}]V_m(t).
\]
Thus we replace the last vector $V_m(t)$ by the constant vector $\sum_jw_{a+j}[t^{j}]V_m(t)$, where $a$ is the sum of the exponents chosen in the first $m-1$ legs.
The summand of one word becomes a sum of $\prod_{j=1}^{m-1}(nD_j+1)$ pure tensors over $A$, and there are $b^{n}$ words.
This is \eqref{eq:src:3.3}.

Over the integers the greatest common divisor of the coefficients of $P^{n}$ is one, so the weights $w_e$ are found by the extended Euclidean algorithm.
Every other step of the construction is explicit.
\end{proof}

\begin{remark}\label{src:3.2:rem1}
The estimate \eqref{eq:src:3.3} concerns the rank, and the extraction for a fixed format.
It does not give a small bound on the bit size of the weights $w_e$ or of the resulting decomposition that is uniform in $n$.
\end{remark}

\subsection{Removing denominators of sublinear exponent}
\label{sec:src:3.3}

Suppose that we cannot decompose $T^{\otimes n}$ cheaply, but that we can decompose a multiple $s^{a_n}T^{\otimes n}$ of it, where $s$ is a fixed element of $A$ that we are not allowed to invert.
This is what a decomposition over $A[1/s]$ gives after clearing denominators, and Step 1 of the proof of \cref{src:3.1} is an instance.
The theorem below removes the factor $s^{a_n}$ under two conditions: the exponents $a_n$ grow more slowly than $n$, and $T$ has small asymptotic rank modulo $s$.
Its hypothesis is weaker than the bounded saturation of \cref{src:3.9}, where the exponent is constant.
The proof never divides by $s$ and never cancels $s$, so $s$ may be a zero divisor.

\begin{theorem}\label{src:3.5}
Let $s\in A$ and $r\ge 1$, and suppose $\tR_{A/sA}(\overline T)\le r$.
Suppose that for every $n\ge 1$ there are integers $a_n\ge 0$ with $a_n=o(n)$ such that
\begin{equation}\label{eq:src:3.4}
R_A\bigl(s^{a_n}\,T^{\otimes n}\bigr)\le r^{n}\exp(o(n)).
\end{equation}
Then $\tR_A(T)\le r$.
The same assertion holds for the relative cost from a positive source $Q$, where each scaled power is obtained from the corresponding power of the source and the hypothesis on the quotient uses the reduction of the source: if $\rho_{A/sA}(\overline T\mid\overline Q)\le r$ and
\[
s^{a_n}\,T^{\otimes n}\preceq_A q_n\,Q^{\otimes n}\qquad\text{with } q_n\le r^{n}\exp(o(n))
\]
for integers $a_n\ge 0$ with $a_n=o(n)$, then $\rho_A(T\mid Q)\le r$.
\end{theorem}

\begin{proof}
We lift a decomposition modulo $s$ to $A$.
This writes a block $W=T^{\otimes k}$ as a cheap tensor $B$ plus an error $sE$ that is divisible by $s$.
Then we expand $W^{\otimes N}=(B+sE)^{\otimes N}$.
A term with few error factors is cheap because $B$ is cheap.
A term with many error factors carries a high power of $s$, and that power lets us apply \eqref{eq:src:3.4} to the factors that are not yet expanded.
Since $a_n=o(n)$, it is enough to stop after $o(N)$ errors, and then the expansion has only $\exp(o(N))$ terms.

\smallskip\noindent
Step 1: the block.
Fix $\epsilon>0$.
Since $\tR_{A/sA}(\overline T)\le r<r+\epsilon$, there is $k\ge 1$ with $R_{A/sA}(\overline T^{\otimes k})\le(r+\epsilon)^{k}$.
Put $W=T^{\otimes k}$.
Lifting the vectors of such a decomposition to $A$ gives a tensor $B$ with $R_A(B)\le(r+\epsilon)^{k}$ such that the entries of $W-B$ lie in $sA$.
So
\[
W=B+sE
\]
for some tensor $E$ over $A$.
The decomposition modulo $s$ may have zero terms, and then $B=0$; this includes the case that $s$ is a unit and $A/sA$ is the zero ring.
Set $c=\max(1,R_A(E))$.

\smallskip\noindent
Step 2: the stopped expansion.
Fix $N\ge 1$ and put
\[
h=1+\max_{0\le j\le N}a_{kj},\qquad a_0=0.
\]
We expand $W^{\otimes N}=(B+sE)^{\otimes N}$ one factor at a time, from left to right.
At each factor a branch of the expansion chooses $B$ or $sE$, and we call the choice of $sE$ an error.
We stop a branch at its $h$-th error.
A branch with fewer than $h$ errors is expanded completely: its term is a tensor product of $N-j$ copies of $B$ and $j<h$ copies of $sE$, in some order.
A stopped branch has made its $h$-th error at some position $l\le N$: its term is the tensor product of a prefix, made of $l-h$ copies of $B$ and $h$ copies of $sE$, with the unexpanded suffix $W^{\otimes(N-l)}$.
The tensor $W^{\otimes N}$ is the sum of the terms of all branches.

\smallskip\noindent
Step 3: the cost of one branch.
Write the right-hand side of \eqref{eq:src:3.4} as $r^{n}g(n)$ with $g(n)=\exp(o(n))$, and put $g(0)=1$.
A completely expanded branch with $j<h$ errors has rank at most
\[
R_A(B)^{N-j}\,R_A(sE)^{j}\le(r+\epsilon)^{k(N-j)}c^{\,j}\le(r+\epsilon)^{kN}c^{\,h}.
\]
In a stopped branch the prefix carries the scalar $s^{h}$.
Since $0\le N-l\le N$, the definition of $h$ gives $h>a_{k(N-l)}$.
We move the factor $s^{a_{k(N-l)}}$ of $s^{h}$ into the suffix and keep the rest, $s^{h-a_{k(N-l)}}$, in one leg of the prefix.
This uses only a nonnegative remaining exponent, so it is valid when $s$ is a zero divisor.
The suffix becomes
\[
s^{a_{k(N-l)}}\,W^{\otimes(N-l)}=s^{a_{k(N-l)}}\,T^{\otimes k(N-l)},
\]
which has rank at most $r^{k(N-l)}g(k(N-l))$ by \eqref{eq:src:3.4}; for $l=N$ the suffix is $\one$.
So the whole suffix is decomposed cheaply at once.
The rank of the term of a stopped branch is at most
\[
(r+\epsilon)^{k(l-h)}\,c^{\,h}\,r^{k(N-l)}\,g(k(N-l))\le(r+\epsilon)^{kN}\,c^{\,h}\max_{0\le j\le N}g(kj),
\]
where we used $r\ge 1$.

\smallskip\noindent
Step 4: the number of branches.
There are $\binom Nj$ completely expanded branches with $j$ errors.
A stopped branch is determined by the positions of its $h$ errors, so there are at most $\binom Nh$ stopped branches.
The number of branches is at most $\sum_{j\le h}\binom Nj$.

\smallskip\noindent
Step 5: the estimates.
The block size $k$ is fixed.
The maximum of a sublinear sequence over the indices up to $kN$ is sublinear in $N$: given $\delta>0$ we have $a_n\le\delta n$ for $n\ge n_0$, so $\max_{j\le N}a_{kj}\le\max\bigl(\max_{n<n_0}a_n,\ \delta kN\bigr)$.
Hence $h=o(N)$, and eventually $h\le N$.
The same argument applied to $\log g$ gives $\max_{0\le j\le N}g(kj)=\exp(o(N))$.
Also $c^{\,h}=\exp(o(N))$.
For the number of branches we use, for example, the entropy estimate
\[
\sum_{j\le h}\binom Nj\le(h+1)\Bigl(\frac{eN}{h}\Bigr)^{h}\qquad\text{when } h\le N/2,
\]
whose right-hand side is $\exp(o(N))$ because $h=o(N)$.
Altogether
\[
R_A(W^{\otimes N})\le(r+\epsilon)^{kN}\exp(o(N)).
\]
Taking roots of order $kN$ gives $\tR_A(T)\le r+\epsilon$, and letting $\epsilon$ tend to zero proves the assertion.

\smallskip\noindent
Relative cost.
The proof uses the same expansion with restrictions in the place of decompositions.
In Step 1 we lift the leg maps of a restriction $\overline W\preceq_{A/sA}b\,\overline Q^{\otimes k}$ with $b\le(r+\epsilon)^{k}$, as in the proof of \cref{src:3.2}.
This gives $W=B+sE$ with $B\preceq_A b\,Q^{\otimes k}$, and $E$ is a restriction of finitely many copies of $Q^{\otimes k}$ because $Q$ is positive.
In Step 3 the suffix $s^{a_{k(N-l)}}T^{\otimes k(N-l)}$ is a restriction of at most $r^{k(N-l)}\exp(o(N))$ copies of $Q^{\otimes k(N-l)}$ by hypothesis.
Tensor products multiply the numbers of copies and sums add them, as in Step 6 of the proof of \cref{src:3.1}, and the count of Steps 4 and 5 is unchanged.
\end{proof}

\begin{remark}\label{src:3.3:rem1}
If the exponents $a_n$ are bounded and the factor $\exp(o(n))$ in \eqref{eq:src:3.4} is polynomial in $n$, then $h$ is bounded and the stopped expansion has only polynomially many branches.
For a fixed block size $k$ and a fixed $\epsilon$ the proof then gives $R_A(W^{\otimes N})\le(r+\epsilon)^{kN}\poly(N)$.

A linear bound on the growth of the exponents $a_n$ does not suffice.
For the relative cost this is shown by \cref{src:2.12}.
There $V$ is a discrete valuation ring with uniformizer $\pi$, and $T=\diag(1,\pi)$, $Q=\diag(1,\pi^{2})$.
Multiplying the first basis vector of one leg by $\pi$ sends $Q$ to $\pi T$, so $\pi^{n}T^{\otimes n}\preceq_V Q^{\otimes n}$ for all $n$.
Thus the hypothesis on the scaled powers holds with $s=\pi$, $r=1$ and the linear exponents $a_n=n$.
Modulo $\pi$ the two tensors become equal, so the hypothesis on the quotient holds as well.
But $\rho_V(T\mid Q)=(1+\sqrt2)/2>1$.
\end{remark}

\subsection{Facts from commutative algebra and geometry}
\label{sec:src:3.4}

The remaining tools use the geometry of the set of tensors of rank at most $r$, over fields and over $\Z$.
We collect here the classical facts that we use, with their places in the Stacks Project \cite{Stacks}.
They are statements of commutative algebra and of the geometry of schemes of finite type.
None of them is a statement about tensor rank over a ring.

We recall the terms.
A ring is of finite type over $\Z$ if it is generated as a ring by finitely many elements.
A domain is normal if it is integrally closed in its fraction field, and the normalization of a domain is its integral closure in its fraction field.
The height $\operatorname{ht}\mathfrak q$ of a prime ideal $\mathfrak q$ is the largest length of a chain of prime ideals that descends from $\mathfrak q$.
A discrete valuation ring, or DVR, is a local principal ideal domain that is not a field.
The embedding dimension of a Noetherian local ring with maximal ideal $\mathfrak n$ and residue field $k$ is the dimension of the $k$-vector space $\mathfrak n/\mathfrak n^{2}$.
A prime ideal of a ring containing $\Z$ lies over $(p)$ if it contains the prime number $p$.

\begin{theorem}[{\cite{Stacks}}]\label{src:3.6}
The following facts hold.
\begin{enumerate}[label=(\roman*)]
\item A finite-type $\Z$-algebra is Nagata, and the normalization of a reduced such algebra is a finite module \cite[Proposition 10.162.16 and Lemma 29.55.11]{Stacks}.
\item For a finite-type domain $U$ containing $\Z$, a prime $\mathfrak q$ over $(p)$ satisfies the dimension formula
\[
\operatorname{ht}\mathfrak q=1+\operatorname{trdeg}_{\Q}\Frac U-\operatorname{trdeg}_{\F_p}\kappa(\mathfrak q)
\]
\cite[Lemma 10.113.1]{Stacks}; the formula holds with equality because $\Z$ is universally catenary.
\item A Noetherian normal domain is the intersection, in its fraction field, of its localizations at the primes of height one, and these localizations are DVRs \cite[Lemma 15.24.19]{Stacks}.
\item A Noetherian local ring with embedding dimension equal to Krull dimension is regular and is a domain \cite[Lemma 10.106.2]{Stacks}.
\end{enumerate}
\end{theorem}

In (i) we only use the consequence that is stated: the normalization of a domain of finite type over $\Z$ is a finite module over the domain.
The second imported statement concerns images and dimensions.
A subset of a Noetherian scheme is constructible if it is a finite union of sets of the form $Z\cap O$ with $Z$ closed and $O$ open.

\begin{theorem}[{\cite[Sections 29.22, 5.23, 33.18--33.19 and 33.43]{Stacks}}]\label{src:3.7}
The following facts hold.
\begin{enumerate}[label=(\roman*)]
\item The image of a constructible set under a finite-type morphism of Noetherian schemes is constructible (Chevalley's theorem).
\item The constructible topology on an affine prime spectrum is compact.
\item For finite-type constructible incidences over a field, the dimension of the image is at most the dimension of the incidence minus any common lower bound on its nonempty fiber dimensions.
That is, let $W$ be a constructible subset of a scheme of finite type over a field, mapped by a morphism of finite type to another such scheme; if every nonempty fiber of $W$ over its image has dimension at least $e$, then the image has dimension at most $\dim W-e$.
\end{enumerate}
We also use Noether normalization and the normalization of curves of finite type over a field.
\end{theorem}

\subsection{Border rank over a field}

Over a field there is a way to bound the asymptotic rank of $T$ without decomposing $T$ itself: it is enough that $T$ is a limit of tensors of rank at most $b$.
Over an arbitrary field the word limit is given a meaning through the Zariski closure.
Fix a format, that is, the dimensions $n_1,\dots,n_m$ of the legs.
For a field $L$ and an integer $b\ge 0$, the factorization map with $b$ terms sends a list of vectors $u_{ij}\in L^{n_j}$, where $1\le i\le b$ and $1\le j\le m$, to the tensor
\[
\sum_{i=1}^{b}u_{i1}\otimes\cdots\otimes u_{im}.
\]
Its image is the set of tensors of rank at most $b$ over $L$.
The map is given by polynomials, and its image need not be closed.

\begin{definition}\label{src:3.4:def1}
Let $K$ be a field and $T$ a tensor over $K$.
The geometric border rank of $T$ is the least $b$ for which the image of $T$ over an algebraic closure of $K$ belongs to the Zariski closure of the image of the factorization map with $b$ terms.
\end{definition}

The definition is made for fields.
It does not assert that there is an analogous border rank with values in a ring, and we do not define one.
When we say that a geometric fiber of a tensor over a ring has border rank at most $b$, we mean the geometric border rank of that fiber.

The next lemma is the passage from border rank to asymptotic rank.
A point in the closure of the tensors of rank at most $b$ can be reached along a curve, and along the curve the tensor has a decomposition into $b$ pure tensors whose vectors are Laurent series in a parameter $t$.
Taking a power and reading off one coefficient gives a decomposition of $T^{\otimes n}$ with $b^{n}$ times a polynomial number of terms.

\begin{lemma}\label{src:3.8}
Over any field $K$, if a tensor $T$ has geometric border rank at most $b$, then $\tR_K(T)\le b$.
\end{lemma}

\begin{proof}
An algebraic closure of $K$ is a pure extension of $K$, even as an inclusion of abelian groups, so by \cref{src:2.5} the asymptotic rank does not change when we pass to it.
We may therefore assume that $K$ is algebraically closed.
For $b=0$ the image of the factorization map is the zero tensor, which is closed, so $T=0$ and the statement is immediate.
Let $b>0$.

\smallskip\noindent
Step 1: the closure and its open part.
The factorization map with $b$ terms is a polynomial map $\varphi$ from an affine space $Y$ to the affine space of tensors of the given format.
Let $X$ be the closure of its image, with the reduced structure.
It is irreducible because $Y$ is.
By Chevalley's theorem (\cref{src:3.7}) the image $\varphi(Y)$ is constructible, and it is dense in $X$, so it contains a nonempty open subset $X_0$ of $X$.
By hypothesis the tensor $T$ is a point of $X$; we call it the target.
If $X$ has dimension zero it is a single point, the target is already in the image, and $R_K(T)\le b$.
So let $\dim X>0$.

\smallskip\noindent
Step 2: a curve through the target.
We choose an integral curve $\Gamma\subset X$ through the target whose generic point lies in $X_0$.
One way to obtain it is the following.
Take a finite Noether normalization $\nu\colon X\to\A^{d}$ of the affine variety $X$, where $d=\dim X$.
The bad set $X\setminus X_0$ is closed of dimension smaller than $d$, and its image under the finite morphism $\nu$ is closed of dimension smaller than $d$.
Select a line $\ell\subset\A^{d}$ through the image of the target that is not contained in the image of the bad set; such a line exists because that image is a proper closed subset of $\A^{d}$.
The line is cut out by $d-1$ linear equations, so locally at the target the inverse image $\nu^{-1}(\ell)$ is cut out in $X$ by $d-1$ equations, and by the height bound every component of $\nu^{-1}(\ell)$ through the target has dimension at least one.
Since $\nu$ is finite, $\nu^{-1}(\ell)$ has dimension at most one.
So a component $\Gamma$ of $\nu^{-1}(\ell)$ through the target has dimension one and maps onto the line.
It is not contained in the bad set, because the line is not contained in the image of the bad set.
Hence the generic point of $\Gamma$ lies in $X_0$.

\smallskip\noindent
Step 3: a decomposition over a field of Laurent series.
Let $F$ be the function field of $\Gamma$.
The generic point of $\Gamma$ lies in the image of $\varphi$, so its fiber under $\varphi$ is a nonempty scheme of finite type over $F$.
Such a scheme has a closed point, and the residue field $F'$ of a closed point is a finite extension of $F$.
This gives vectors with entries in $F'$, the factor parameters, whose pure tensors add up to the generic tensor of $\Gamma$.
Normalize $\Gamma$ in the extension $F'$.
The normalization is a curve that is finite over $\Gamma$ (\cref{src:3.7}), so it has a point over the target.
The local ring of this point is a DVR, and its residue field is $K$ because $K$ is algebraically closed.
After the choice of a uniformizer $t$ the completion of this local ring is $K[[t]]$.
The coordinates of the ambient tensor space are regular functions at this point and take the values of the entries of $T$ there.
Thus we have a tensor $T(t)$ with entries in $K[[t]]$ and constant term $T(0)=T$, and a decomposition of $T(t)$ into $b$ pure tensors whose vectors have entries in $K((t))$.

\smallskip\noindent
Step 4: clearing poles and taking a coefficient.
The vectors have poles of bounded order.
Choose $a\ge 0$ so large that
\[
t^{a}\,T(t)=\sum_{i=1}^{b}w_{i1}(t)\otimes\cdots\otimes w_{im}(t)
\]
with vectors $w_{ij}(t)$ that have entries in $K[[t]]$.
The $n$-th tensor power of this identity expresses $t^{an}\,T(t)^{\otimes n}$ as a sum of $b^{n}$ pure tensors of power series vectors.
Take the coefficient of $t^{an}$ on both sides.
On the left it is $T^{\otimes n}$.
On the right, for each of the $b^{n}$ summands we expand the first $m-1$ legs into powers of $t$ up to $t^{an}$, and for each choice of exponents in these legs we take in the last leg the single coefficient that brings the total exponent to $an$.
This gives at most $(an+1)^{m-1}$ pure tensors over $K$ for each summand, so
\[
R_K(T^{\otimes n})\le b^{n}(an+1)^{m-1}.
\]
Taking $n$-th roots gives $\tR_K(T)\le b$ over the algebraic closure, and by the first paragraph the bound descends to the original field.
\end{proof}

\subsection{Bounded saturation}

We come to the tool for rings of mixed characteristic such as $\Z$.
The setting is a tensor $T$ whose entries lie in a ring $U$, and a larger ring $P$ over which $T$ has a decomposition into $r$ pure tensors.
The typical case is the universal tensor of rank at most $r$ in a given format.
There $P$ is the polynomial ring over $\Z$ in the coordinates of vectors $y_{ij}$, with $1\le i\le r$ and $1\le j\le m$, the tensor is $T=\sum_{i}y_{i1}\otimes\cdots\otimes y_{im}$, and $U$ is the subring of $P$ generated by the entries of $T$.
A bound on the asymptotic rank of $T$ over $U$ is inherited by every tensor, over every ring $A$, that is the image of $T$ under a ring map $U\to A$.
In \cref{sec:src:4} the same setting occurs with the multiplication tensor of a universal algebra.

Over $P$ the powers $T^{\otimes n}$ have rank at most $r^{n}$.
The proof of \cref{src:2.5} regroups such a decomposition: it writes $T^{\otimes n}$ as a linear combination, with coefficients in $P$, of at most $r^{n}\poly(n)$ pure tensors whose entries are $0$ and $1$.
To find coefficients in $U$ is then a problem of linear algebra with an integer matrix, and it can be solved up to integer denominators.
The coefficients that come out lie in
\[
S=P\cap U_{\Q},
\]
the set of elements of $P$ that have a positive integer multiple in $U$.
Here $U_{\Q}=U\otimes\Q$, and the intersection is formed inside $P_{\Q}=P\otimes\Q$.
We call $S$ the saturation of $U$ in $P$, and we say that the saturation is bounded if one positive integer $D$ satisfies $DS\subset U$.
In that case $D\,T^{\otimes n}$ has rank at most $r^{n}\poly(n)$ over $U$ for every $n$, with the same $D$, and \cref{src:3.5} removes the factor $D$.

The theorem below gives conditions for bounded saturation.
They concern the primes of height one of the normalization $\overline U$ of $U$.
We call such a prime vertical if it contains a prime number $p$, and horizontal if it contains none.
In geometric terms $\Spec\overline U$ lies over $\Spec\Z$, and a vertical prime defines a divisor inside the fiber over $p$.
An element of $S$ has no pole along a horizontal prime, because its denominator is an integer.
The conditions make sure that it has no pole along a vertical prime either: over each $p$ there is only one vertical prime, and the valuation of $P$ at the prime ideal $pP$ controls it.
Then $S$ is contained in $\overline U$, which is a finite module over $U$.

In words, the three conditions say the following.
In (i), the prime number $p$ generates a prime ideal of the parameter ring $P$, and modulo $p$ the image of the parameter space is still dense in the family $\Spec(U/pU)$.
In (ii), the family modulo $p$ has a single irreducible component.
In (iii), the ring $U$ is normal near the generic point of that component.

\begin{theorem}\label{src:3.9}
Let $U\subset P$ be finite-type domains containing $\Z$, with $P$ normal.
Assume for every rational prime $p$ noninvertible in $U$ that:
\begin{enumerate}[label=(\roman*)]
\item $pP$ is a proper prime ideal and $\Spec(P/pP)\to\Spec(U/pU)$ is dominant on underlying spaces;
\item $\Spec(U/pU)$ is irreducible;
\item its generic point lies in a normal open of $\Spec U$.
\end{enumerate}
Then $S=P\cap U_{\Q}$, formed in $P_{\Q}$, is a finite $U$-module; in particular a fixed positive integer $D$ satisfies $DS\subset U$.
If a tensor $T$ over $U$ has $R_P(T)\le r$ with $r\ge 1$, then
\begin{equation}\label{eq:src:3.5}
R_U\bigl(D\,T^{\otimes n}\bigr)\le r^{n}\poly(n).
\end{equation}
If additionally every geometric prime fiber of $T$ over $U$ has asymptotic rank at most $r$, then $\tR_U(T)\le r$.
\end{theorem}

\begin{proof}
An element of $S$ lies in the normalization of $U$ because it has no pole along any prime of height one; this is checked in Steps 1 to 4 and gives the integer $D$.
The coefficients of $T^{\otimes n}$ are then found by linear algebra over the integers up to the factor $D$, and \cref{src:3.3,src:3.5} remove $D$.

\smallskip\noindent
Step 1: the normalization.
Let $\overline U$ be the normalization of $U$ in its fraction field.
By \cref{src:3.6}(i) it is finite over $U$.
It embeds in $P$: an element of $\Frac U\subset\Frac P$ that is integral over $U$ is integral over the normal domain $P$, so it lies in $P$.

\smallskip\noindent
Step 2: the vertical primes.
Let $p$ be a prime number and let $\mathfrak q$ be a prime of height one of $\overline U$ over $(p)$.
Then $p$ is not invertible in $U$, so conditions (i) to (iii) hold for $p$.
Let $\mathfrak q_0=\mathfrak q\cap U$ be the contraction of $\mathfrak q$ to $U$.
We apply the dimension formula of \cref{src:3.6}(ii) to $\mathfrak q$ in $\overline U$ and to $\mathfrak q_0$ in $U$.
The fraction fields of $U$ and $\overline U$ agree, and the residue field $\kappa(\mathfrak q)$ is a finite extension of $\kappa(\mathfrak q_0)$ because $\overline U$ is finite over $U$.
So the two formulas have the same right-hand side, and $\mathfrak q_0$ has height one.

By (ii) there is a unique minimal prime of $U$ over $pU$, and by the principal ideal theorem it has height one.
It is contained in $\mathfrak q_0$, which also has height one.
Hence $\mathfrak q_0$ is the unique minimal prime over $p$, the generic point of $\Spec(U/pU)$.

By (iii) the local ring $U_{\mathfrak q_0}$ is normal.
The normalization of $U_{\mathfrak q_0}$ is the localization of $\overline U$ at the complement of $\mathfrak q_0$ in $U$, so this localization equals $U_{\mathfrak q_0}$ and is a local ring.
Therefore there is a unique prime of the normalization $\overline U$ over $\mathfrak q_0$, and it is $\mathfrak q$.

By (i) the ideal $pP$ is prime, so $\Spec(P/pP)$ is irreducible with generic point $pP$.
The map to $\Spec(U/pU)$ is dominant, so it sends this generic point to the generic point $\mathfrak q_0$.
That is, $pP\cap U=\mathfrak q_0$.
The prime $pP\cap\overline U$ of $\overline U$ lies over $\mathfrak q_0$, hence
\[
pP\cap\overline U=\mathfrak q .
\]

\smallskip\noindent
Step 3: comparison of two valuations.
The local ring $P_{pP}$ is a DVR, because $P$ is a Noetherian normal domain and $pP$ is a nonzero principal prime ideal, of height one.
The local ring $\overline U_{\mathfrak q}$ is a DVR by \cref{src:3.6}(iii).
By Step 2 the DVR $P_{pP}$ dominates $\overline U_{\mathfrak q}$: it contains it, and its maximal ideal contracts to the maximal ideal of $\overline U_{\mathfrak q}$.
A uniformizer of $\overline U_{\mathfrak q}$ maps to a nonunit of $P_{pP}$, and a unit remains a unit.
So the valuation of $P_{pP}$ restricts on $\Frac U$ to a positive multiple of the valuation of $\overline U_{\mathfrak q}$.

\smallskip\noindent
Step 4: bounded saturation.
Let $f\in S$.
Let $\mathfrak q$ be a vertical prime of height one of $\overline U$, over $(p)$.
Since $f\in P$, the valuation of $P_{pP}$ is nonnegative on $f$, and by Step 3 the valuation of $\overline U_{\mathfrak q}$ is nonnegative on $f$ as well.
So $f$ has nonnegative value at all vertical primes.
At a horizontal prime $\mathfrak q'$ of height one of $\overline U$ every nonzero integer is a unit of $\overline U_{\mathfrak q'}$, and $f\in U_{\Q}$ has an integer denominator, so $f\in\overline U_{\mathfrak q'}$.
Thus $f$ lies in the localization of $\overline U$ at every prime of height one, and the intersection theorem of \cref{src:3.6}(iii) gives $f\in\overline U$.
Hence $S$ is a submodule of the finite $U$-module $\overline U$, and since $U$ is Noetherian, $S$ is a finite $U$-module.
Choose finitely many generators of $S$ and one positive integer $D$ that clears their denominators.
Then $DS\subset U$.
This proves bounded saturation.

\smallskip\noindent
Step 5: the rank of $D\,T^{\otimes n}$.
Take a fixed decomposition of $T$ into $r$ pure tensors over $P$.
Its $n$-th power is a sum of $r^{n}$ pure tensors, one for each word of length $n$ in the $r$ terms.
As in the proof of \cref{src:2.5}, we group the entries of each powered leg vector by the multiset of scalar entries of the original vectors whose product they are.
For a fixed leg there are polynomially many such multisets, because the original $r$ vectors of that leg have a fixed number of entries.
Each powered leg vector becomes a combination, with coefficients that are monomials in the original entries, of vectors with entries zero or one.
So $T^{\otimes n}$ is a combination, with coefficients $c_\tau\in P$, of at most $r^{n}\poly(n)$ pure tensors $G_\tau$ with integer entries zero or one.
The equality of the coordinates is an integer linear system
\[
Lc=b,
\]
where the columns of the integer matrix $L$ are the tensors $G_\tau$, the vector $b$ consists of the entries of $T^{\otimes n}$ and lies in $U$, and a solution $c$ over $P$ is known.

Put $L$ in integer Smith normal form, by row and column operations that are invertible over $\Z$.
In the new unknowns and with the new right-hand side $b'$, whose entries are still in $U$, the system consists of equations $d_ic_i=b_i'$ with nonzero integers $d_i$, and of equations $0=b_i'$ for the zero rows.
The known solution over $P$ gives $c_i=b_i'/d_i$, an element of $P\cap U_{\Q}=S$.
The equations on zero rows have zero right-hand sides, because they hold in $P$ and $U$ embeds in $P$.
Multiplying by $D$ gives $Dc_i\in U$.
So the system with right-hand side $Db'$ has a solution in $U$, with zeros in the unknowns that do not occur in any equation.
Undoing the integral row and column operations gives a solution over $U$ of $Lc=Db$.
This expresses $D\,T^{\otimes n}$ as a combination over $U$ of the tensors $G_\tau$, and each coefficient is absorbed into one leg.
This proves \eqref{eq:src:3.5}.

\smallskip\noindent
Step 6: removing $D$.
Suppose that every geometric prime fiber of $T$ over $U$ has asymptotic rank at most $r$.
If $D=1$, the bound \eqref{eq:src:3.5} already gives $\tR_U(T)\le r$.
Let $D>1$.
If the quotient $U/DU$ is the zero ring there is nothing to check, and we regard the asymptotic rank there as zero.
Otherwise $U/DU$ is a ring of finite characteristic, and \cref{src:3.3} gives
\[
\tR_{U/DU}(\overline T)=\max_{\mathfrak p}\tR_{\kappa(\mathfrak p)}(T_{\mathfrak p}),
\]
the maximum over the primes $\mathfrak p$ of $U$ that contain $D$.
Each term is at most $r$ by the assumption on the fibers.
Now \cref{src:3.5}, applied with $s=D$ and the constant exponents $a_n=1$, removes the fixed scalar $D$ from \eqref{eq:src:3.5} and gives $\tR_U(T)\le r$.
\end{proof}

\begin{remark}\label{src:3.4:rem1}
The parameterization in \cref{src:3.9} need not be homogeneous.
More generally, conditions (i) to (iii) enter the proof only through Steps 2 and 3, and it is enough to verify directly their outcome: every vertical prime of height one of the finite normalization $\overline U$ is dominated by a valuation of the parameter ring over the corresponding rational prime.
What has to be controlled is every vertical prime of the normalization.
It is not enough to know that the set of bad rational primes is small.

The normality hypothesis (iii) at the generic points of the special fibers is essential to this proof.
Without it the normalization can have several vertical primes over the same generic point $\mathfrak q_0$, and the parameter valuation dominates only one of them.
To know that the parameter fiber dominates the underlying reduced fiber $\Spec(U/pU)$ is therefore not a substitute for the domination of every vertical divisor of the normalization.
\end{remark}

\subsection{Formats in which the residue fields determine the asymptotic rank}
\label{sec:src:3.5}

The question of this section has a complete answer for some formats, also in mixed characteristic.
For matrices, and for tensors of order three with one leg of dimension two, the equations of the tensors of border rank at most $r$ are known, and they have the same form in every characteristic.
We show that this is what is needed: when the equations with integer coefficients give all equations modulo every prime, the universal tensor of rank at most $r$ has no integer denominators to clear, and the residue fields decide whether the asymptotic rank is at most $r$.

We fix a format $n_1\times\cdots\times n_m$ and an integer $r\ge 1$.
Let $\Z[X]$ be the polynomial ring with one variable $X_\alpha$ for each coordinate $\alpha$ of the format.
Let $\Z[Y]$ be the polynomial ring in the coordinates of vectors $y_{ij}$ of length $n_j$, for $1\le i\le r$ and $1\le j\le m$.
The rank parameterization with $r$ terms is the ring map
\[
\phi\colon\Z[X]\longrightarrow\Z[Y]
\]
that sends $X_\alpha$ to the entry at $\alpha$ of the tensor $\sum_{i=1}^{r}y_{i1}\otimes\cdots\otimes y_{im}$.
It is homogeneous: every $\phi(X_\alpha)$ is a form of degree $m$, so $\phi$ sends forms of degree $d$ in $X$ to forms of degree $md$ in $Y$.
Its kernel $I=\ker\phi$ is therefore a homogeneous ideal.
The elements of $I$ are the relations with integer coefficients that hold between the entries of all tensors of rank at most $r$.
For a prime $p$ let $\phi_p\colon\F_p[X]\to\F_p[Y]$ be the reduction of $\phi$, and let $I_p=\ker\phi_p$.
The reduction of $I$ modulo $p$, that is, the image of $I$ in $\F_p[X]$, is contained in $I_p$.
It can be smaller.
A polynomial $F$ with $\phi(F)\in p\,\Z[Y]$ reduces to an element of $I_p$, and nothing forces $F$ to be congruent modulo $p$ to an element of $I$.

\begin{theorem}\label{src:3.10}
Write $\phi\colon\Z[X]\to\Z[Y]$ for a fixed homogeneous rank parameterization of tensors with $r$ terms, $I=\ker\phi$, and $I_p=\ker\phi_p$ for its reduction over $\F_p$.
Suppose that for every prime $p$ the reduction of $I$ agrees with $I_p$ in all homogeneous degrees at least a common $k\ge 1$.
Then every tensor of this format over every commutative ring whose geometric prime fibers have border rank at most $r$ has asymptotic rank at most $r$.
It suffices that for every prime the two ideals agree on every coordinate chart $X_\alpha\ne 0$, that is, after $X_\alpha$ is inverted.
\end{theorem}

\begin{proof}
The ring generated by the entries of the universal tensor of rank at most $r$ is $U=\Z[X]/I$, and it sits inside the parameter ring $P=\Z[Y]$.
The hypothesis says that in degrees divisible by $k$ an element of $U$ that is divisible by $p$ in $P$ is divisible by $p$ in $U$.
So the part of $U$ in these degrees has no integer denominators to clear, and \cref{src:2.5} applies to it directly.

\smallskip\noindent
Step 1: a subring that is pure in $P$.
Identify $U=\Z[X]/I$ with its image in $P=\Z[Y]$.
The ring $U$ is graded by the degree in $X$, and we write $U_d$ for its part of degree $d$.
Let
\[
V=\bigoplus_{j\ge 0}U_{jk}
\]
be the Veronese subring of $U$ of order $k$.
We claim that $V$ is pure in $P$ as an inclusion of abelian groups.

Let $p$ be a prime and let $v\in V$ be divisible by $p$ in $P$.
The ideal $pP$ is homogeneous, so every homogeneous component of $v$ is divisible by $p$ in $P$, and we may assume $v\in U_{jk}$.
If $j=0$ then $v$ is an integer that is divisible by $p$ in $\Z[Y]$, hence in $\Z$.
Let $j\ge 1$ and write $v=\phi(F)$ with $F\in\Z[X]$ homogeneous of the positive degree $jk$.
Since $\phi(F)$ is divisible by $p$, the reduction of $F$ lies in $I_p$, and because $jk\ge k$ it lies in the reduction of $I$.
So there is a homogeneous relation $G\in I$ of degree $jk$ that lifts the reduction of $F$.
Subtract it: the remaining polynomial $F-G$ is divisible by $p$ in $\Z[X]$, say $F-G=pH$ with $H$ homogeneous of degree $jk$.
Then $v=\phi(F-G)=p\,\phi(H)$, and the image $\phi(H)$ of $v$ divided by $p$ is in $U_{jk}\subset V$.

Thus $V\cap pP=pV$ for every prime $p$.
Iterating over prime powers and combining coprime divisibilities gives $V\cap NP=NV$ for every positive integer $N$; we use that $P$ has no torsion.
The integer Smith normal form now implies the descent of finite integer linear systems.
Indeed, a system with integer matrix and right-hand side in $V$ becomes, after integral row and column operations, a list of equations $d_ic_i=b_i'$ with $b_i'\in V$ and of equations $0=b_i'$.
If it has a solution in $P$, then $b_i'$ is divisible by $d_i$ in $P$, hence in $V$, and it has a solution in $V$.
This is purity of $V\subset P$ as an inclusion of abelian groups.

\smallskip\noindent
Step 2: the universal tensor.
Let $\mathbf X$ be the tensor over $U$ whose entry at $\alpha$ is the class of $X_\alpha$.
The entries of its power $\mathbf X^{\otimes k}$ are classes of monomials of degree $k$, so they lie in $U_k\subset V$.
Over $P$ the tensor $\mathbf X$ is the sum of the $r$ pure tensors $y_{i1}\otimes\cdots\otimes y_{im}$, so $\mathbf X^{\otimes k}$ has rank at most $r^{k}$ in $P$.
By \cref{src:2.5} the asymptotic rank over $V$ equals the asymptotic rank over $P$, and
\[
\tR_V\bigl(\mathbf X^{\otimes k}\bigr)\le r^{k}.
\]

\smallskip\noindent
Step 3: specialization.
Let $A$ be a commutative ring and $T$ a tensor of the given format over $A$ whose geometric prime fibers have border rank at most $r$.
Let $F\in I$.
Over an algebraically closed field the polynomial $F$ vanishes at every tensor of rank at most $r$, because $\phi(F)=0$.
So it vanishes on the Zariski closure of these tensors, which is the set of tensors of border rank at most $r$.
In particular $F$ vanishes at every geometric prime fiber of $T$.
This means that $F$, evaluated at the entries of $T$, lies in every prime ideal of $A$, so it is nilpotent.
Hence $X_\alpha\mapsto T_\alpha$ defines a ring map from $U$ to the reduced ring $A_{\mathrm{red}}$, the quotient of $A$ by its nilradical, and this map sends $\mathbf X$ to the image $T_{\mathrm{red}}$ of $T$.
We specialize the bound of Step 2 along the restriction of this map to $V$:
\[
\tR_{A_{\mathrm{red}}}\bigl(T_{\mathrm{red}}^{\otimes k}\bigr)\le\tR_V\bigl(\mathbf X^{\otimes k}\bigr)\le r^{k}.
\]
The asymptotic rank of a $k$-th power is the $k$-th power of the asymptotic rank.
Taking $k$-th roots gives $\tR_{A_{\mathrm{red}}}(T_{\mathrm{red}})\le r$, and nil invariance (\cref{src:3.2}) gives $\tR_A(T)\le r$.

\smallskip\noindent
Step 4: the chart criterion.
Suppose that for every prime $p$ and every $\alpha$ the reduction $\overline I$ of $I$ and the ideal $I_p$ agree after $X_\alpha$ is inverted.
The quotient $I_p/\overline I$ is a finitely generated graded module over $\F_p[X]$ that vanishes after any $X_\alpha$ is inverted.
So a power of each individual coordinate $X_\alpha$ kills its finite list of generators, and the module is annihilated by a power of the irrelevant ideal, the ideal generated by all the $X_\alpha$.
Its graded components of sufficiently high degree are therefore zero.
So for each prime $p$ the two ideals agree in all degrees from some degree $k_p$ on.

To find one $k$ for all primes it is enough to show that there are only finitely many possibly bad primes, that is, that $\overline I=I_p$ for all but finitely many $p$.
The kernel of the parameterization is computed by elimination.
Let $\Gamma\subset\Z[X,Y]$ be the ideal of the graph, generated by the polynomials $X_\alpha-\phi(X_\alpha)$.
Over any field the kernel of the parameterization is the intersection of the ideal generated by the same polynomials with the polynomial ring in $X$.
Over $\Q$, take a Gr\"obner basis of the graph ideal with monic elements, for a monomial order that eliminates $Y$.
Only finitely many integers occur as denominators in this basis and in the finitely many identities that certify it: the expressions of the basis elements through the generators and of the generators through the basis, and the reductions to zero of the S-polynomials.
Invert these integers.
For a prime $p$ that divides none of them, all these identities can be reduced modulo $p$, so the reduction of the basis is a Gr\"obner basis of the graph ideal over $\F_p$.
Its elements that involve only $X$ generate $I_p$.
Each of them is the reduction of a polynomial in $X$ that lies in the graph ideal over $\Q$ and has denominators prime to $p$; a multiple of this polynomial by an integer prime to $p$ lies in $I$, because $\Z[X]/I$ has no torsion.
So $I_p=\overline I$ at the remaining primes, and the full kernels agree there.
For the common $k$ we take a large degree that works for the finitely many exceptional primes.
\end{proof}

For matrices the hypothesis of the theorem is the classical theorem on determinantal ideals, and the result is a formula in terms of ranks over the residue fields.
The second part of the corollary treats tensors of any order whose fibers have asymptotic rank at most one.

\begin{corollary}\label{src:3.11}
For every finite matrix $T$ over a commutative ring $A$,
\[
\tR_A(T)=\max_{\mathfrak p\in\Spec A}\rank_{\kappa(\mathfrak p)}T_{\mathfrak p}.
\]
The same conclusion over all primes holds for a tensor of arbitrary order when its asymptotic rank over the residue field is at most one at every prime: then
\[
\tR_A(T)=\max_{\mathfrak p\in\Spec A}\tR_{\kappa(\mathfrak p)}(T_{\mathfrak p}).
\]
\end{corollary}

\begin{proof}
Let $T$ be a matrix and let $r$ be the largest of the ranks of the matrices $T_{\mathfrak p}$.
Over a field the tensor rank of a matrix is its rank, and the rank of a Kronecker power of a matrix is the power of its rank.
So $\tR_{\kappa(\mathfrak p)}(T_{\mathfrak p})=\rank_{\kappa(\mathfrak p)}T_{\mathfrak p}$.
The inequality $\tR_A(T)\ge r$ comes from specialization to the fields $\kappa(\mathfrak p)$ and this multiplicativity of matrix rank.

For the opposite inequality let $r\ge 1$.
The rank parameterization with $r$ terms sends the generic matrix $X$ to a product of a generic matrix with $r$ columns and a generic matrix with $r$ rows.
Over every field its kernel is the ideal generated by the minors of size $r+1$ of the generic matrix.
The minors with integer coefficients belong to the integral kernel $I$, and they generate every reduced kernel $I_p$, by the classical theorem on determinantal ideals \cite{BV88}.
Thus the reduction of $I$ equals $I_p$ in every degree, and \cref{src:3.10} applies with $k=1$.
The closure of the image of the parameterization over an algebraically closed field is the zero set of the kernel, that is, the set of matrices of rank at most $r$.
So the geometric prime fibers of $T$ have border rank at most $r$, and $\tR_A(T)\le r$.

If $r=0$, every entry of $T$ lies in every prime ideal of $A$.
Rank zero at every prime thus means that the finitely many entries are nilpotent, and a sufficiently large tensor power of $T$ is zero.
Then $\tR_A(T)=0$.

Now let $T$ be a tensor of any order with $\tR_{\kappa(\mathfrak p)}(T_{\mathfrak p})\le 1$ for every prime $\mathfrak p$.
Over a field the rank of a flattening is at most the tensor rank, and it is multiplicative under Kronecker powers.
So an asymptotic rank at most one over a field forces every flattening rank to be at most one.
A nonzero tensor over a field with this property is pure, as one sees by successively splitting off its legs: the flattening that separates the first leg writes the tensor as a vector tensored with a tensor of order $m-1$, which has the same property.
The rank parameterization with one term sends each $X_\alpha$ to a monomial in $Y$.
Its image $U$ is therefore a subring of $P=\Z[Y]$ spanned by monomials, and the monomials of $P$ that are not in $U$ span a complement.
So $U$ is a direct summand of $P$ as an abelian group, and the inclusion is pure in the additive sense.
By \cref{src:2.5} the universal tensor $\mathbf X$ has $\tR_U(\mathbf X)=\tR_P(\mathbf X)\le 1$.
A polynomial in the kernel of the parameterization vanishes at every pure tensor and at zero over every field, hence at every fiber of $T$.
As in Step 3 of the proof of \cref{src:3.10} we specialize from $U$ to the reduced base ring and use nil invariance, and get $\tR_A(T)\le 1$.
If some fiber $T_{\mathfrak p}$ is nonzero, the right-hand side of the formula is one and base change gives equality.
If all fibers are zero, the entries of $T$ are nilpotent and both sides are zero, as for matrices.
\end{proof}

The next corollary concerns tensors of order three with a first leg of dimension two.
In its statement $m$ and $n$ denote the dimensions of the second and third legs, not the order of the tensor or the exponent of a power.
We write $\operatorname{Flat}_j(T)$ for the matrix flattening of $T$ that separates leg $j$ from the other two legs.
So $\operatorname{Flat}_2(T)$ is a matrix of size $m\times 2n$ and $\operatorname{Flat}_3(T)$ a matrix of size $n\times 2m$.

\begin{corollary}\label{src:3.12}
For every $2\times m\times n$ tensor $T$ over a commutative ring $A$,
\[
\tR_A(T)=\max_{\mathfrak p}\max\bigl\{\rank\operatorname{Flat}_2(T_{\mathfrak p}),\ \rank\operatorname{Flat}_3(T_{\mathfrak p})\bigr\}.
\]
\end{corollary}

\begin{proof}
The theorem of Conca, De Negri and Stojanac \cite[Theorem 4.1]{CDS20}, which holds in every characteristic, identifies the ideal of the secant varieties of the Segre product of three projective spaces of this format with the ideal generated by the appropriate minors of the second and third flattenings.
For the tensors of border rank at most $r$ these are the minors of size $r+1$.
The kernel of the rank parameterization with $r$ terms is that ideal.
This includes finite fields: over $\F_p$ the minors lie in the kernel, and the two ideals become equal after extension to the algebraic closure, so they are equal, because the equality of two nested vector spaces can be tested after a field extension.
The same minors with integer coefficients vanish identically on the rank parameterization, so they lie in $I$.
They therefore generate each reduced kernel $I_p$, and the hypotheses of \cref{src:3.10} hold with $k=1$.

Let $r$ be the right-hand side of the formula, and let $r\ge 1$.
Every geometric prime fiber of $T$ satisfies the minors of size $r+1$ of the two flattenings, so it has border rank at most $r$, and \cref{src:3.10} gives $\tR_A(T)\le r$.
The reverse inequality is the flattening bound over the fields $\kappa(\mathfrak p)$, which is multiplicative under Kronecker powers.
A leg of dimension one reduces the statement to the matrix case of \cref{src:3.11}.
If $r=0$ the entries of $T$ are nilpotent and both sides are zero, as before.
\end{proof}

\section{Integral descent from geometric models}
\label{sec:src:14}

In \cref{sec:src:3} two theorems turned rank bounds over fields into a bound on the asymptotic rank over an arbitrary ring, for all tensors of a parameterized family at once.
\Cref{src:3.10} asks that the equations of a rank variety be the same in every characteristic.
\Cref{src:3.9} asks that the rank variety over $\Z$ have an irreducible fiber over every prime number and be normal at the generic point of each such fiber.
Both are conditions on the rank variety itself.
The first could be checked for matrices and for the $2\times m\times n$ format, where the equations are known in every characteristic (\cref{src:3.11,src:3.12}).

This section gives a third condition, which asks for neither equations nor normality of the rank variety.
It asks for a second scheme $E$ with a proper map onto the rank variety over $\Z$, such that $E$ is normal and has an irreducible fiber over every prime number.
We call $E$ a proper model.
In all our examples the proper model comes from a family of linear spaces of dimension $r$ that sweeps out the tensors of border rank at most $r$ and is parameterized by a projective scheme with irreducible fibers.
The planes spanned by two points of the Segre variety form such a family once the pairs of equal points have been replaced by a blowup, and the spans of finite subschemes of length $r$ form another.

The criterion is \cref{src:14.3:prop1}, and it has four consequences.
Firstly, in every tensor format, a tensor whose geometric fibers at all primes have border rank at most three has asymptotic rank at most three (\cref{src:14.3:thm1}).
Secondly, if all flattenings of all fibers have rank at most two, the asymptotic rank over the ring is the largest of these flattening ranks (\cref{src:14.3:cor1}).
Thirdly, for symmetric tensors on a free module of rank two, the asymptotic rank over any ring is the largest rank of certain matrices $H_j$ over the residue fields (\cref{src:14.4:thm1}).
Fourthly, for tensors that are symmetric within blocks of legs, with enough legs in each block, the bound descends through rank seven (\cref{src:14.5:thm1}).

The last two subsections do not use proper models.
In the $3\times 3\times 3$ format the tensors of border rank at most four form a hypersurface; we show that one integer polynomial of degree nine is its equation in every characteristic, and then \cref{src:3.10} applies (\cref{src:14.6:thm1}).
In \cref{sec:src:14.7} a Jacobian computation at the words of a covering code gives rank bounds that hold for all tensors of a format over all rings (\cref{src:14.7:thm1}).

We keep the conventions of \cref{sec:src:3}.
The ring $A$ is commutative and not the zero ring, and $T_{\mathfrak p}$ is the image of a tensor $T$ over the residue field $\kappa(\mathfrak p)$ of a prime $\mathfrak p$ of $A$.
A geometric prime fiber of $T$ is the image of $T$ over an algebraic closure of some $\kappa(\mathfrak p)$.
The geometric border rank of a tensor over a field $K$, defined before \cref{src:3.8}, is the least $b$ such that over an algebraic closure of $K$ the tensor lies in the Zariski closure of the set of sums of $b$ pure tensors.
A rational prime is a prime number $p$; the name keeps the primes of $\Z$ apart from the prime ideals of other rings.

\subsection{The proper model criterion}
\label{sec:src:14.3}

The setting is that of \cref{src:3.9}, and we describe it with the notation of \cref{src:3.10}.
A parameterization consists of a polynomial ring $P=\Z[Y_1,\dots,Y_b]$ and a tensor $T$ of a fixed format with entries in $P$.
The main example is the sum of $r$ pure tensors whose factors have independent variables as entries.
Let $\Z[X]$ be the polynomial ring with one variable $X_\alpha$ for each coordinate $\alpha$ of the format, and let $\phi\colon\Z[X]\to P$ send $X_\alpha$ to the entry $T_\alpha$.
We write $U=\phi(\Z[X])$ for the image, which is the subring of $P$ generated by the entries of $T$, and $I=\ker\phi$.
Then $T$ is a tensor over $U$.
We call it the universal tensor, and we call the elements of $I$ the integral kernel equations.
If a tensor $T'$ of the same format over a ring $A$ satisfies these equations, then $X_\alpha\mapsto T'_\alpha$ defines a ring homomorphism $U\to A$ which carries $T$ to $T'$, and $\tR_A(T')\le\tR_U(T)$ by base change.
A bound on $\tR_U(T)$ is therefore a bound for all such tensors at once.

The scheme $\Spec U$ is the closed subscheme of the affine space $\Spec\Z[X]$ of tensors defined by $I$.
It is the closure over $\Z$ of the image of the parameterization, the rank variety of the opening paragraphs.
Its fiber over a rational prime $p$ needs care.
Let $\phi_p\colon\F_p[X]\to\F_p[Y]$ be the reduction of $\phi$ modulo $p$, and let $I_p=\ker\phi_p$.
The zero set of $I_p$ is the closure of the image of the reduced parameterization, by which we mean the parameterization read over $\F_p$ or over an algebraic closure $\overline{\F}_p$.
The fiber $\Spec(U/pU)$ is the zero set of the ideal $I\,\F_p[X]$ generated by the reductions of the elements of $I$.
This ideal is contained in $I_p$, and a priori it can be smaller; the fiber may then be larger than the closure of the image.

There is a second difficulty.
The tensor $T$ has rank at most $r$ over $P$, and we want a bound over the smaller ring $U$.
The proof of \cref{src:3.9} obtains it from bounded saturation: one integer $D\ge 1$ satisfies $D\,(P\cap U_\Q)\subseteq U$, where $U_\Q=U\otimes\Q$ and the intersection is taken in $P\otimes\Q$.
There, bounded saturation came from the irreducibility of the fibers $\Spec(U/pU)$ and the normality of $\Spec U$ at their generic points.
The criterion below derives it from a scheme $E$ that lies over $\Spec U$.

\begin{proposition}\label{src:14.3:prop1}
Let $P=\Z[Y_1,\dots,Y_b]$ and let $U\subset P$ be the image of an integral polynomial parameterization of a fixed tensor $T$, so that the coordinates of the universal tensor $T$ generate $U$.
Suppose that $R_P(T)\le r$.
Suppose there is a normal integral scheme $E$ of finite type over $\Z$, proper and dominant over $\Spec U$, with the following properties for every rational prime $p$:
\begin{enumerate}[label=(\arabic*)]
\item $E_{\F_p}$ is irreducible;
\item its image in the ambient tensor space over $\overline{\F}_p$ is the closure of the image of the reduced parameterization;
\item every geometric prime fiber of $T$ over $U$ has geometric border rank at most $r$.
\end{enumerate}
Then $\tR_U(T)\le r$.
In particular, if a tensor of this format over a ring $A$ satisfies all the integral kernel equations in every geometric prime fiber, its asymptotic rank over $A$ is at most $r$.
\end{proposition}

We call a scheme $E$ as in the proposition a proper model of the parameterization.
In hypothesis (2) the ambient tensor space over $\overline{\F}_p$ is $\Spec\overline{\F}_p[X]$, and the image is that of $E_{\F_p}$, extended to $\overline{\F}_p$, under $E\to\Spec U\subseteq\Spec\Z[X]$.
Hypothesis (3) does not depend on $p$.

The proof follows that of \cref{src:3.9}, and $E$ supplies the two facts that were hypotheses there.
Because $E$ is normal, its map to $\Spec U$ lifts to the normalization $\Spec\overline U$, and the lift is surjective.
The fiber of $\Spec\overline U$ over $p$ is then the image of the irreducible $E_{\F_p}$, so $\overline U$ has only one prime $\mathfrak q$ of height one over $p$, and hypothesis (2) identifies it with $pP\cap\overline U$.
An element of $P$ therefore has no pole along $\mathfrak q$.
This is the control of denominators that bounded saturation needs.

\begin{proof}
For $r=0$ the tensor $T$ is zero and the bound $\tR_U(T)\le 0$ is trivial, so we assume $r\ge 1$ in Steps 1 to 4.

\smallskip\noindent
Step 1: the normalization.
Let $\overline U$ denote the normalization of $U$ in its fraction field.
It is finite over $U$ by \cref{src:3.6}.
An element of $\Frac U$ that is integral over $U$ is integral over $P$, and $P$ is normal, so $\overline U\subset P$.

The proper dominant map $E\to\Spec U$ factors through $\Spec\overline U$.
Since $E$ is integral and dominant over $\Spec U$, the field $\Frac U$ embeds in its function field.
On any affine open $\Spec C$ of $E$, the pullback of an element of $\overline U$ is a rational function that is integral over the normal domain $C$, hence it is regular.
The factored map is proper: its graph is closed in $E\times_{\Spec U}\Spec\overline U$, which is proper over $\Spec\overline U$.
It is dominant, and thus surjective.
So its special fibers $E_{\F_p}\to\Spec(\overline U/p\overline U)$ are surjective, and for the same reason the maps $E_{\F_p}\to\Spec(U/pU)$ are surjective.

\smallskip\noindent
Step 2: the primes over a rational prime.
Fix a rational prime $p$.
It is not a unit in $P$, hence not in $\overline U$, and $\Spec(\overline U/p\overline U)$ is not empty.
As the image of the irreducible $E_{\F_p}$ it is irreducible.
So $\overline U$ has a unique minimal prime $\mathfrak q$ over $p$, which has height one by the principal ideal theorem.
In the same way $\Spec(U/pU)$ is irreducible.

The contraction $pP\cap U$ is the generic prime of $\Spec(U/pU)$.
The ideal $pP\cap U$ is the kernel of $U\to P/pP$, so it corresponds to $I_p/I\,\F_p[X]$ in $U/pU=\F_p[X]/I\,\F_p[X]$.
By surjectivity the image of $E_{\F_p}$ is the fiber $\Spec(U/pU)$, and by hypothesis (2) the same underlying closed set is the zero set of $I_p$, the closure of the image of the reduced parameterization.
The comparison takes place over $\overline{\F}_p$, and two closed subsets of the affine space over $\F_p$ with the same points over $\overline{\F}_p$ are equal.
Hence the prime $I_p$ is the radical of $I\,\F_p[X]$.

The prime $\mathfrak q$ contracts to this prime.
Its contraction $\mathfrak q\cap U$ contains $p$, and it has height one by the dimension formula of \cref{src:3.6}: the domains $U$ and $\overline U$ have the same fraction field, and the residue field of $\mathfrak q$ is finite over that of $\mathfrak q\cap U$ because the normalization is finite.
So $\mathfrak q\cap U$ is minimal over $p$, and $\mathfrak q\cap U=pP\cap U$.
On the other hand the prime $pP\cap\overline U$ contains $p$, hence contains $\mathfrak q$, and it has the same contraction to $U$.
Incomparability for integral extensions gives
\[
pP\cap\overline U=\mathfrak q .
\]

\smallskip\noindent
Step 3: bounded saturation.
Both $P_{pP}$ and $\overline U_{\mathfrak q}$ are discrete valuation rings, and by Step 2 the first dominates the second.
A uniformizer of $\overline U_{\mathfrak q}$ maps to a nonunit of $P_{pP}$ and a unit remains a unit, so the valuation of $P_{pP}$ restricts on $\Frac\overline U$ to a positive multiple of the valuation of $\overline U_{\mathfrak q}$.
Hence $P_{pP}\cap\Frac\overline U=\overline U_{\mathfrak q}$.

Let $f\in P\cap U_\Q$, and let $\mathfrak q'$ be a prime of height one of $\overline U$.
If $\mathfrak q'$ contains a rational prime $p$, we call it vertical; it is then the prime $\mathfrak q$ of Step 2, and $f\in P\subseteq P_{pP}$ gives $f\in\overline U_{\mathfrak q'}$.
Otherwise we call it horizontal; the localization at $\mathfrak q'$ then inverts the nonzero integers, and $f\in U_\Q\subseteq\overline U_{\mathfrak q'}$.
A Noetherian normal domain is the intersection of its localizations at the primes of height one (\cref{src:3.6}).
This intersection theorem now implies
\[
P\cap U_{\Q}\subseteq\overline U .
\]
It follows that $P\cap U_\Q$ is a finite $U$-module.
Clearing the denominators of finitely many generators gives one fixed positive integer $D$ with $D\,(P\cap U_\Q)\subseteq U$.

\smallskip\noindent
Step 4: the bound over $U$.
We apply the last part of the proof of \cref{src:3.9} to a decomposition of $T$ into $r$ pure tensors over $P$.
It groups the terms of the $n$th power of the decomposition by the monomials that occur in each leg and solves the resulting integer linear system by the Smith normal form.
It uses only the integer $D$ of Step 3, and it gives \eqref{eq:src:3.5}:
\[
R_U(D\,T^{\otimes n})\le r^{n}\poly(n).
\]
If $D=1$, this bound already gives $\tR_U(T)\le r$.
Let $D>1$.
Then $U/DU$ is a nonzero ring of finite characteristic.
Every prime fiber of $T$ over $U/DU$ has asymptotic rank at most $r$, by hypothesis (3) and \cref{src:3.8}, and \cref{src:3.3} gives $\tR_{U/DU}(T)\le r$.
The removal of denominators, \cref{src:3.5} with $s=D$ and $a_n=1$, proves $\tR_U(T)\le r$.

\smallskip\noindent
Step 5: specialization.
Let $T'$ be a tensor of this format over a ring $A$ that satisfies the integral kernel equations in every geometric prime fiber, and let $f\in I$.
The element $f(T')\in A$ vanishes in every $\kappa(\mathfrak p)$, so it lies in every prime of $A$ and is nilpotent.
Hence the kernel equations hold in the reduced ring $A_{\mathrm{red}}$, and the universal tensor specializes to the image of $T'$ under a ring homomorphism $U\to A_{\mathrm{red}}$.
So $\tR_{A_{\mathrm{red}}}(T')\le r$, and nil invariance (\cref{src:3.2}) gives the same bound over $A$.
\end{proof}

The hypothesis of the last sentence of the proposition holds when every geometric prime fiber of the tensor lies in the closure of the image of the parameterization over its field, because an element of $I$ vanishes on this image and on its closure.
For the parameterization by sums of $r$ pure tensors, this says that all geometric prime fibers have geometric border rank at most $r$.

All proper models of this section are total spaces of vector bundles, and for these the properness is automatic.

\begin{remark}\label{src:14.3:rem1}
Let $V$ be the free $\Z$-module of all tensors of the format.
We also write $V$ for the affine space $\Spec\Z[X]$ of tensors, whose points with values in a ring $R$ are the elements of $V\otimes R$.
The criterion applies when $E$ is the total space of a vector subbundle $\mathcal S\subseteq V\otimes\mathcal O_B$ of the constant tensor bundle on a proper smooth integral scheme $B$ over $\Z$.
The total space is closed in the product of $B$ with the affine tensor space, so its map to tensor space is proper.
It is a vector bundle over $B$, so it is integral and smooth over $\Z$, hence normal, and its fiber over a field is irreducible when that of $B$ is.
What remains to be checked in each case concerns the image of $E$: that the map to $V$ lands in $\Spec U$ and is dominant, and hypotheses (2) and (3).
\end{remark}

The statements about the image are checked in the same way each time, so we put the argument in a lemma.
For an algebraically closed field $k$, a value of the parameterization over $k$ is a tensor $T(y)\in V\otimes k$ obtained by substituting a point $y$ of the parameter space $k^b$ for the variables.
The set of values is the image of the parameterization over $k$.

\begin{lemma}\label{src:14.3:lem1}
Fix a parameterization, with $P$, $T$, $U$, $I$ and $V$ as above.
Let $B$ be an integral scheme that is proper over $\Z$, let $\mathcal S\subseteq V\otimes\mathcal O_B$ be a vector subbundle, and let $E$ be its total space.
Suppose that for every algebraically closed field $k$ there is a dense open subset $B_k^\circ$ of the fiber $B_k$ with two properties:
\begin{enumerate}[label=(\alph*)]
\item every vector in the fiber of $\mathcal S$ at a point of $B_k^\circ$ with values in $k$ is a value of the parameterization over $k$;
\item the values of the parameterization at the points of some dense subset of $k^b$ lie in such fibers.
\end{enumerate}
Then:
\begin{enumerate}[label=(\roman*)]
\item for every algebraically closed field $k$, the image of $E_k$ in $V\otimes k$ is the closure of the image of the parameterization over $k$;
\item the map $E\to V$ factors through $\Spec U$, and $E\to\Spec U$ is proper and dominant;
\item every geometric prime fiber of the universal tensor over $U$ lies in the closure of the image of the parameterization over its field.
\end{enumerate}
\end{lemma}

\begin{proof}
The map $E\to V$ is proper, as in \cref{src:14.3:rem1}.

(i) The image of $E_k$ is closed.
The part of $E_k$ over $B_k^\circ$ is dense in $E_k$, and by (a) its points with values in $k$ map to values of the parameterization.
So the image of $E_k$ lies in the closure of the image of the parameterization.
By (b) the values at a dense subset of $k^b$ lie in the image of $E_k$.
This image is closed and $y\mapsto T(y)$ is continuous, so all values lie in it, and so does their closure.

(ii) An element $f\in I$ vanishes at all values of the parameterization over every algebraically closed field, hence by (i) on the image of every $E_k$.
So its pullback to $E$ vanishes at every geometric point, and it is zero because $E$ is reduced.
Thus $E\to V$ factors through $\Spec U$, by a proper map.
Let $k$ be an algebraic closure of $\Frac P$.
The tensor $T$, read over $k$, is the value of the parameterization at the point $(Y_1,\dots,Y_b)$, so by (i) it lies in the image of $E_k$.
As a point of $\Spec U$ it lies over the generic point, because $U\subseteq P\subseteq k$.
So the map is dominant.

(iii) The proper dominant map $E\to\Spec U$ is surjective.
Let $x$ be a point of $\Spec U$ with values in an algebraically closed field $k$.
The fiber of $E$ over $x$ is a nonempty scheme of finite type over $k$, so it has a point with values in $k$.
Thus the tensor $x$ lies in the image of $E_k$, and (i) applies.
\end{proof}

In the situation of \cref{src:14.3:lem1}, hypothesis (2) of the criterion is statement (i) for $k=\overline{\F}_p$, and hypothesis (3) follows from statement (iii) when the values of the parameterization are sums of $r$ pure tensors.

\subsection{Border rank at most three in every format}
\label{loc:S05:rank-three}

We now build proper models for sums of two and of three pure tensors in an arbitrary format.
For two terms the parameter space is the set of pairs of points of the Segre variety, and the linear space attached to a pair is the plane spanned by the two points.
The plane is not defined when the two points coincide, and blowing up the diagonal repairs this.
For three terms the parameter space is the Hilbert scheme of three points on the Segre variety, and the linear space is the span of the three points.
The span is too small when the three points lie on a line, and again a blowup repairs this.

Fix a format $n_1\times\dots\times n_m$.
We write $V=\bigotimes_i\Z^{n_i}$ for the module of tensors and $X=\prod_i\PP^{n_i-1}_{\Z}$ for the Segre variety in $\PP(V)$, the projective space of lines in $V$.
The points of $X$ are the nonzero pure tensors up to scaling.
We write $V^*$ for the module of linear forms on $V$, and we call a coordinate $\alpha$ of $V$ a slot; it is a tuple of indices, one for each leg.

The result is that for $r\le 3$ the hypothesis on the geometric fibers is all that is needed, in every format and over every ring.

\begin{headline}
\begin{theorem}\label{src:14.3:thm1}
For every order and finite tensor format over every nonzero commutative ring $A$, if all geometric prime fibers of $T$ have geometric border rank at most $r$ for $r\in\{1,2,3\}$, then $\tR_A(T)\le r$.
\end{theorem}
\end{headline}

The theorem stops at three for a geometric reason.
The criterion asks for a normal model, and the proof obtains normality from a parameter space that is smooth over $\Z$: for three points of the Segre variety the Hilbert scheme, blown up along the collinear triples, is such a space.
The Hilbert scheme of four or more points on a smooth variety of dimension at least three has singular points, for instance the scheme defined by the square of the maximal ideal of a point, and we do not control them.
\Cref{sec:src:14.5} reaches rank seven for tensors with enough symmetry, by a relaxed form of the criterion (\cref{src:14.5:prop1}).

For $r=1$ the theorem is contained in \cref{src:3.11}.
For $r=2$ and $r=3$ it follows from \cref{src:14.3:prop1} once a proper model is found.
For $r=3$ the base of the model is obtained from the Hilbert scheme $H$ of three points of $X$ by blowing up the locus $D$ where the span of the three points is only a line.
The blowup is smooth over $\Z$ if $D$ is.
To see that $D$ is smooth we identify it with the scheme of triples of points on the lines that lie in the Segre variety, and for this we need these lines as a scheme over $\Z$.
We describe them first.

For each leg $j$, flatten a tensor into the matrix whose rows are indexed by the index of leg $j$ and whose columns are indexed by the indices of all other legs.
The $2\times 2$ minors of these matrices are quadratic forms on $V$, which we call the Segre quadrics.
They vanish on pure tensors, and they cut out the Segre variety over $\Z$ in the following sense.
Let $w$ be a tensor over a ring $R$ on which all Segre quadrics vanish, with $w_\alpha=1$ for some slot $\alpha$.
Then $w=\bigotimes_j a_j$, where the entry of $a_j\in R^{n_j}$ at an index $u$ is the entry of $w$ at the slot obtained from $\alpha$ by replacing its $j$th index by $u$.
We call the $a_j$ the normalized factors of $w$.
To see this, take the minors of the flattening for the first leg that contain the entry $w_\alpha=1$: they say that $w=a_1\otimes w'$, where $w'$ is the slice of $w$ at the index $\alpha_1$, and one continues with $w'$.

A line over a ring $R$ is a direct summand $\Lambda\subseteq V\otimes R$ of rank two.
Let $A,B$ be a local basis of $\Lambda$; in the discussion of lines these two letters denote tensors, and the base ring is called $R$.
The line lies in $X$ if every Segre quadric vanishes identically on it, that is, if the quadric evaluated at $sA+tB$ is the zero polynomial in the variables $s,t$.
The lines that lie in $X$ are the points of a closed subscheme of the Grassmannian $\operatorname{Gr}(2,V)$, the relative scheme of lines in $X$.

\begin{lemma}\label{src:14.3:lem2}
The relative scheme of lines in the Segre product $X$ is the disjoint union, over the legs $i$ with $n_i\ge 2$, of the schemes
\[
\operatorname{Gr}(2,\Z^{n_i})\times\prod_{j\ne i}\PP^{n_j-1}_{\Z}.
\]
A plane $W$ in leg $i$ together with a line $\ell_j$ in every other leg $j$ corresponds to the line $W\otimes\bigotimes_{j\ne i}\ell_j$.
The statement concerns schemes over $\Z$, so it compares the points with values in every ring; a classification of the points with values in fields would be weaker.
\end{lemma}

\begin{proof}
Write $F$ for the scheme of lines and $G_i$ for the $i$th product.
For a point $(W,(\ell_j))$ of $G_i$ with values in a ring, the elements of $W\otimes\bigotimes_{j\ne i}\ell_j$ are locally of the form $w\otimes c$ with a fixed $c$, so this is a line that lies in $X$.
This defines a morphism from the disjoint union of the $G_i$ to $F$.

Over an algebraically closed field, two distinct pure tensors $a=\bigotimes_ja_j$ and $b=\bigotimes_jb_j$ on a line of pure tensors can differ in their projective factors in only one leg.
Otherwise, if they differ in the legs $i$ and $i'$, the flattening of their sum that separates leg $i$ from the others is $a_i\otimes a'+b_i\otimes b'$ with independent $a_i,b_i$ and independent $a',b'$; it has rank two, and the sum is not pure.
So the line is $\spn(a_i,b_i)\otimes c$ with a pure tensor $c$ in the other legs.

For two slots $\alpha,\beta$ and a basis $A,B$ of a line, the minor $A_\alpha B_\beta-A_\beta B_\alpha$ is a coordinate of the line, well defined up to a unit.
By the last paragraph, at every geometric point of $F$ this coordinate is nonzero for two suitable slots that differ only at one leg.
A cover of $F$ is therefore given by the open subschemes $F_{\alpha\beta}$ on which the coordinate at two such slots is invertible.

Fix two slots $\alpha=(u,\gamma)$ and $\beta=(v,\gamma)$ that differ only at leg $i$; here $u\ne v$ are indices of leg $i$ and $\gamma$ is a multi-index of the other legs.
Let $\Lambda$ be a point of $F_{\alpha\beta}$ with values in a ring $R$.
On this chart we choose basis vectors $A,B$ of the line with
\[
A_\alpha=1,\quad A_\beta=0,\quad B_\alpha=0,\quad B_\beta=1 .
\]
The Segre quadrics vanish at $A$ and at $B$, so both are pure over $R$ itself, the products of their normalized factors.
Write $A=a_i\otimes a'$ and $B=b_i\otimes b'$, where $a'$ and $b'$ are the products of the normalized factors in the legs other than $i$; then $a'_\gamma=b'_\gamma=1$, and the entries of $a_i$ and $b_i$ at $(u,v)$ are $(1,0)$ and $(0,1)$.
In the flattening that separates leg $i$ from the other legs, take the minor of $sA+tB$ with the rows $u,v$ and the columns $\gamma,\gamma'$, for any other multi-index $\gamma'$:
\[
\det\begin{pmatrix} s & s\,a'_{\gamma'}\\ t & t\,b'_{\gamma'}\end{pmatrix}=st\,\bigl(b'_{\gamma'}-a'_{\gamma'}\bigr).
\]
Its mixed coefficient is the difference between the corresponding entries of $b'$ and $a'$.
All these differences vanish because the line lies in $X$, so $a'=b'$.
The vectors $a_i,b_i$ span a direct summand $W$ of rank two, by the chosen minor, and the normalized factors of $a'$ span lines $\ell_j$.
So $\Lambda=W\otimes\bigotimes_{j\ne i}\ell_j$ comes from a point of $G_i$.

Conversely, if the image of a point $(W,(\ell_j))$ of some $G_{i'}$ lies in $F_{\alpha\beta}$, then $i'=i$: for $i'\ne i$ the slots $\alpha,\beta$ have the same index in leg $i'$, and the coordinate of the line $W\otimes c$ at these slots is zero.
The construction above then returns $W$ and the $\ell_j$.
This constructs the inverse of the morphism on each chart $F_{\alpha\beta}$ and proves the statement for schemes.
\end{proof}

In the proof of the theorem, each step verifies one property of the base $B$ of a vector bundle to which \cref{src:14.3:rem1,src:14.3:lem1} are then applied.

\begin{proof}[Proof of \cref{src:14.3:thm1}]
Let $r=1$.
By \cref{src:3.8} every $T_{\mathfrak p}$ has asymptotic rank at most one, and the second statement of \cref{src:3.11}, proved there with a ring of monomials, gives $\tR_A(T)\le 1$.

If $\dim V<3$, the format is that of a vector, or of a matrix with a single row or column, possibly with further legs of dimension one.
Every tensor is then pure and the theorem is immediate.
So let $r\in\{2,3\}$ and $\dim V\ge 3$; in particular $X$ is not a point.

Let $P$ be the polynomial ring on the entries of the factors of $r$ pure tensors, $T$ the sum of these pure tensors, and $U\subseteq P$ the image ring.
Then $R_P(T)\le r$, and a tensor over an algebraically closed field has border rank at most $r$ when it lies in the closure of the image of this parameterization.
By \cref{src:14.3:prop1} and the paragraph after its proof, it suffices to find a proper model.
By \cref{src:14.3:rem1,src:14.3:lem1} it suffices to find an integral scheme $B$, proper and smooth over $\Z$ with irreducible fibers over all fields, a subbundle $\mathcal S\subseteq V\otimes\mathcal O_B$ of rank $r$, and dense open subsets $B_k^\circ\subseteq B_k$ with the properties (a) and (b) of \cref{src:14.3:lem1}.
Steps 1 to 3 do this for $r=2$, and Steps 4 to 10 for $r=3$.

\smallskip\noindent
Step 1: the base for $r=2$.
Let $B$ be the blowup of $X\times X$ along the diagonal.
It is proper over $\Z$.
It is smooth over $\Z$ with geometrically integral fibers, since both the ambient scheme and the center are smooth over $\Z$ and the center is a proper subset of each geometric fiber.

\smallskip\noindent
Step 2: the bundle of planes.
Off the diagonal the two Segre points of a pair are distinct, and the lines in $V$ that represent them span a direct summand of rank two.
This plane extends to $B$ as a subbundle of rank two.
Near the diagonal both points lie in a common affine product chart of $X$.
Such a chart sets one homogeneous coordinate of each factor, the base coordinate, equal to $1$, and the remaining coordinates of all factors are its affine coordinates $x=(x_a)$.
A point $x$ is represented by its normalized Segre vector $s(x)\in V$, the tensor product of the normalized coordinate vectors.
The entry of $s(x)$ at the base slot is $1$, and its entry at the slot that differs from the base slot only in the index belonging to $a$ is $x_a$.
On the product of the chart with itself we use the vectors $s(x)$ and $s(y)$, whose common base coefficient is one.
On a blowup chart we write
\[
\delta=y_a-x_a,\qquad y_b-x_b=\delta z_b
\]
for the other affine coordinates $b$.
The entries of $s(y)-s(x)$ are polynomials that vanish for $y=x$, so they are combinations of the differences $y_b-x_b$ and are divisible by $\delta$ on this chart.
The two vectors
\[
s(x),\qquad \frac{s(y)-s(x)}{\delta}
\]
are therefore polynomial there.
At the base slot and at the slot of $a$ their entries are $(1,x_a)$ and $(0,1)$, an invertible minor.
They thus span a direct summand of rank two, which is the span of $s(x)$ and $s(y)$ where $\delta$ is invertible.
The summands on the various charts are morphisms to the Grassmannian $\operatorname{Gr}(2,V)$ that agree on the dense open set of pairs of distinct points.
They agree on overlaps because the Grassmannian is separated and $B$ is reduced, and they glue to a subbundle $\mathcal S$ of rank two.
Its total space $E$ is smooth over $\Z$ and proper over affine tensor space.

\smallskip\noindent
Step 3: the image for $r=2$.
Let $k$ be an algebraically closed field and $B_k^\circ$ the locus of pairs of distinct Segre points, which is dense in the blowup fiber $B_k$.
The fiber of $\mathcal S$ at such a pair is spanned by two pure tensors, so its vectors are sums of two pure tensors: this is (a).
The pairs of pure tensors that are nonzero and not proportional are dense in the parameter space, and the sum of such a pair lies in the plane of the two distinct Segre points it defines: this is (b).
By \cref{src:14.3:lem1} the closed image of $E$ on every geometric fiber is the closure of the set of sums of two pure tensors.
The map from $E$ factors through the integral image $\Spec U$ of the parameterization, and it is dominant, proper and surjective.
All special fibers of $E$ are geometrically integral, and the geometric fibers of the universal tensor lie in the closures of the tensors of rank two over the fields.
The criterion applies.

\smallskip\noindent
Step 4: the Hilbert scheme of three points.
Let $r=3$, and let $H=\Hilb^3(X/\Z)$ be the relative Hilbert scheme.
Its points with values in a ring $R$ are the closed subschemes of $X_R$ that are finite and locally free of rank three over $R$, which we call subschemes of length three.
It is projective over $\Z$ by the standard construction of Hilbert schemes, hence proper.
We verify that it is smooth over $\Z$ with geometrically integral fibers.

Over an algebraically closed field, the finite support of a subscheme of length three fits in an affine product chart: in each factor choose a projective hyperplane that misses the support.
Let $\A^n$ be one standard chart, with $n=\sum_i(n_i-1)$, and let $G$ be the product of the projective linear groups of the factors.
The translates of the open subscheme $\Hilb^3(\A^n/\Z)$ of $H$ under $G$ form a smooth surjective cover: the map $G\times\Hilb^3(\A^n/\Z)\to H$, $(g,Z)\mapsto gZ$, is a restriction of the action map, which differs from a projection by an automorphism of $G\times H$.
So it suffices to work in the chart $\A^n$.

A quotient of length three of the polynomial ring $k[x_1,\dots,x_n]$ over a field has a basis either $1,x_i,x_i^2$ or $1,x_i,x_j$.
The span of $1$ and the images of the coordinates has dimension two or three.
In dimension two the quotient is generated by one coordinate $x_i$, so it is a quotient of $k[x_i]$ of length three.
In dimension three two coordinates complete $1$ to a basis.
The quotients with the first kind of basis form a chart that is an affine space of dimension $3n$ over $\Z$: its coordinates are the coefficients of the monic cubic for $x_i$ and the three coefficients that express each other coordinate in the basis.
The second kind of chart is the product of the chart of $\Hilb^3(\A^2/\Z)$ with monomial basis $1,x_i,x_j$ and an affine space of dimension $3(n-2)$, since each additional coordinate can be an arbitrary linear combination of the three basis elements.
These identifications hold over arbitrary base rings.
The chart of the plane is smooth over $\Z$ by \cref{src:A.1}, so $H$ is smooth over $\Z$.

On both kinds of charts the locus of three distinct reduced points is dense in every geometric fiber: for the first kind use cubics with distinct roots, for the second \cref{src:A.1}.
In a geometric fiber $H_k$ this locus is the image of the open set of triples of distinct points in the irreducible $X_k^3$.
Hence every geometric fiber of $H$ is irreducible as well as smooth.

\smallskip\noindent
Step 5: the evaluation map and the locus $D$.
Let $Z$ be the universal subscheme of length three over $H$, and let $\mathcal F$ be the pushforward to $H$ of the Segre line bundle on $Z$, the restriction of $\mathcal O(1)$ from $\PP(V)$.
It is a vector bundle of rank three.
Restricting linear forms to $Z$ gives the evaluation map
\[
V^*\otimes\mathcal O_H\longrightarrow\mathcal F ,
\]
and the image of its dual $\mathcal F^\vee\to V\otimes\mathcal O_H$ is the span of the subscheme.

The evaluation map has rank at least two at every point.
Otherwise, over an algebraic closure of the residue field, choose a linear form $h$ that vanishes at no point of the support.
It trivializes the restriction of the line bundle, and a linear form $h'$ then evaluates to the function $h'/h$.
These ratios are the affine linear coordinates of the chart $h\ne 0$ of $\PP(V)$, so they generate the coordinate ring of the subscheme.
If the rank were at most one, all of them would be constants, and constants cannot generate a quotient of length three.

Let $D\subseteq H$ be the determinantal subscheme where the rank is at most two, defined by the vanishing of the maximal minors of the evaluation map.

\smallskip\noindent
Step 6: $D$ is the incidence of lines in $X$ and triples of points on them.
We verify that $D$, with its scheme structure, parameterizes the pairs of a line that lies in the Segre variety and a subscheme of length three of that line.
Take a point of $D$ with values in a ring $R$, and denote the corresponding subscheme of $X_R$ again by $Z$.
On a chart of $\Spec R$ with an invertible $2\times 2$ minor, row and column operations bring the evaluation map to a normal form with an identity block of size two; the remaining entries form one column, and they vanish because the $3\times 3$ minors do.
So on $D$ the image of the evaluation map is a direct summand of rank two.
Dually, the vectors on which the kernel of the evaluation map vanishes form a direct summand $\Lambda\subseteq V\otimes R$ of rank two, a line $L=\PP(\Lambda)$.
It contains $Z$, and it is the unique line that does, since the forms that vanish on a line containing $Z$ lie in the kernel of the evaluation map.

The restriction map
\[
H^0(L,\mathcal O_L(2))\longrightarrow H^0(Z,\mathcal O_Z(2)),
\]
read as a map of vector bundles on $\Spec R$, is an isomorphism: both bundles have rank three, and at every geometric point a nonzero quadratic form on a projective line cannot vanish on a subscheme of length three.
The Segre quadrics vanish on $Z$ because $Z\subseteq X_R$.
It follows that they vanish on the line itself, over the ring $R$.
Since these quadrics cut out the Segre variety over $\Z$, the line $L$ lies in $X$.
Conversely, for a subscheme of length three on a line in $X$, the evaluation map factors through a module of rank two and has rank at most two.
These constructions are inverse to each other over arbitrary base rings, by the normal form used above.

\smallskip\noindent
Step 7: $D$ is smooth over $\Z$.
By \cref{src:14.3:lem2} the relative scheme of lines in $X$ is smooth over $\Z$.
By Step 6, $D$ is the relative Hilbert scheme of subschemes of length three of the universal line over it, a bundle of projective lines.
Locally this bundle is a product with $\PP^1$, and after a point of $\PP^1$ has been moved off the support, a subscheme of length three is the zero scheme of a monic cubic.
So $D$ is covered by affine spaces of dimension three over open parts of the scheme of lines, and it is smooth over $\Z$.

\smallskip\noindent
Step 8: the blowup.
Let $B$ be the blowup of $H$ along $D$.
A closed immersion between schemes that are smooth over the same base is locally, in suitable \'etale coordinates relative to the base, the immersion of a coordinate subspace.
The standard charts of such a blowup show that $B$ is smooth over $\Z$ and that the blowup is compatible with base change.
The center is a proper subset of every geometric fiber of $H$: since $\dim V\ge 3$ there are three distinct coordinate tensors, which are three linearly independent Segre points, and the evaluation map has rank three at the subscheme they form.
(An empty center would need no blowup.)
The fibers of $B$ over algebraically closed fields are therefore integral.

\smallskip\noindent
Step 9: the bundle of spans.
Where the evaluation map has rank three, the image of its dual is a subbundle of rank three of $V\otimes\mathcal O_H$, the span of the three points.
This is a rational map from $H$ to the Grassmannian $\operatorname{Gr}(3,V)$, and the maximal minors of the evaluation map are its Pl\"ucker coordinates.
These minors generate the ideal of $D$, which becomes the invertible exceptional ideal on $B$.
Dividing the minors by a local generator of the exceptional ideal gives functions without common zero, hence a morphism from $B$ to the projective space of Pl\"ucker coordinates.
The Pl\"ucker relations hold on the dense locus where the rank is three, hence identically, and we obtain a morphism $B\to\operatorname{Gr}(3,V)$.
Let $\mathcal S$ be the pullback of the tautological subbundle of rank three and $E$ its total space.
It is smooth over $\Z$ and proper over affine tensor space.

\smallskip\noindent
Step 10: the image for $r=3$.
Let $k$ be an algebraically closed field, and let $B_k^\circ$ be the locus of triples of distinct points of $X_k$ that are linearly independent in $\PP(V)$.
It is open in $H_k$ and does not meet $D_k$, so it is an open subset of the blowup fiber $B_k$; it is not empty, hence dense.
The vectors of the fiber of $\mathcal S$ at such a triple are sums of three pure tensors: this is (a).
The triples of pure tensors that are nonzero and linearly independent form a dense open subset of the parameter space, and the sum of such a triple lies in the span of the three Segre points it defines: this is (b).
By \cref{src:14.3:lem1}, the image of $E$ on every fiber over an algebraically closed field is the closure of the image of the parameterization of rank three.
The integral equations of this parameterization vanish on $E$, and $E$ maps properly and dominantly onto the integral image closure $\Spec U$, with all the properties required in \cref{src:14.3:prop1}.
This gives the bound $\tR_U(T)\le 3$ for the universal tensor and its specialization to every tensor with the stated hypothesis on the fibers.
\end{proof}

The theorem has a consequence that needs no hypothesis on border rank, because for small ranks the border rank can be read off from flattenings.
A flattening of a tensor is the matrix obtained from a partition of the legs into two nonempty sets, with rows indexed by the indices of the legs in the first set and columns by those of the second.
Its rank over a field is a lower bound for the rank of the tensor, and it is multiplicative under tensor powers, so it is a lower bound for the asymptotic rank.
The next lemma shows that through rank two this bound is the only obstruction.

\begin{lemma}\label{src:14.3:lem3}
Over an algebraically closed field, a tensor all of whose flattenings have rank at most two has border rank at most two.
\end{lemma}

The proof reduces to legs of dimension two and looks at the space of $2\times 2$ matrices that the tensor spans in its first two legs.
This space has dimension two and takes one of two normal forms.
In the first the tensor is a sum of two pure tensors, and in the second it is a tangent vector to the cone of pure tensors.

\begin{proof}
Discard zero tensors.
If the flattening that separates one leg from the others has rank one, the tensor is the product of a vector in that leg and a tensor on the other legs.
Every flattening of the second factor has the rank of a flattening of the tensor, and the two have the same border rank.
So we split off these singleton legs of rank one.
If at most one leg is left, the tensor is pure.
Otherwise each remaining leg has a singleton flattening of rank two, and we replace the leg by its support, the image of this flattening, which has dimension two.
We call the remaining legs active.
With fewer than three active legs the tensor is a $2\times 2$ matrix, and the claim holds.

With at least three active legs, every flattening has rank two.
Indeed, if a flattening of rank one separated the legs into two sets, the tensor would be a product $T_1\otimes T_2$ of two factors on these sets, each with at least two legs, since singleton cuts of rank one were already removed.
A flattening that crosses the separation, with one active leg from each factor on one side, would then be the Kronecker product of a singleton flattening of $T_1$ and one of $T_2$, and it would have rank four.

In particular the first pair of legs has a space $\Pi$ of dimension two of $2\times 2$ matrices as its support, a pencil.
The determinant is not identically zero on $\Pi$.
Otherwise take two independent matrices of $\Pi$; they and their sum have rank one, so the two matrices have a common left factor or a common right factor, and then so do all matrices of $\Pi$.
This would contradict the dimension of the support of the first or the second leg.
So the determinant is a nonzero quadratic form on $\Pi$, with two projective roots or one double root.

Suppose that the determinant has distinct projective roots.
Its two root matrices have rank one, and their left factors are independent, as are their right factors, for the same reason of support.
In suitable bases $e_0,e_1$ and $f_0,f_1$ of the first two legs the pencil is the span of $e_0f_0$ and $e_1f_1$, and
\[
T=e_0f_0\otimes P+e_1f_1\otimes Q
\]
with nonzero tensors $P,Q$ on the remaining legs.
For every splitting of the remaining legs into two sets $S$ and $S'$, the cross flattening of $T$, which puts the first leg with $S$ and the second leg with $S'$, is block diagonal with the corresponding flattenings of $P$ and $Q$ as blocks.
Its rank is at most two, so each of the two nonzero blocks has rank one.
Thus $P$ and $Q$ are pure, which is immediate if only one leg remains, and $T$ has rank two.

Suppose that the determinant has one double root.
Put the matrix of rank one at this root into the form $e_0f_0$.
A matrix of the pencil that is independent of it is invertible.
In its $2\times 2$ entries the bottom right entry must vanish, because the determinant has a double root at the first matrix, and then the two entries off the diagonal are nonzero.
Subtracting a multiple of the first matrix and rescaling the bases gives the pencil spanned by $e_0f_0$ and $e_0f_1+e_1f_0$, in every characteristic.
Now
\[
T=e_0f_0\otimes P+(e_0f_1+e_1f_0)\otimes Q .
\]
Each cross flattening is a block matrix
\[
\begin{pmatrix} P_S & Q_S\\ Q_S & 0\end{pmatrix}
\]
of rank at most two, where $P_S$ and $Q_S$ are the flattenings of $P$ and $Q$ for the splitting.
Its rank is at least twice the rank of $Q_S$: take a nonsingular square minor of $Q_S$ in both blocks off the diagonal.
So every $Q_S$ has rank one, and $Q$ is pure.

Choose bases in the remaining legs such that $Q$ is the pure coordinate tensor whose indices are all zero.
Then $Q_S$ has a single nonzero entry, equal to $1$, in a distinguished row and a distinguished column.
The same bound on the rank of the block matrix forces every entry of $P_S$ outside this row and this column to be zero: the $3\times 3$ minor formed by that entry and the two unit entries of the blocks off the diagonal equals the entry up to sign.
Taking for $S$ a single leg shows that $P$ has no coefficient with two or more nonzero indices.
Thus $P$ lies in the affine tangent space to the cone of pure tensors at $Q$, which is spanned by the coordinate tensors with at most one nonzero index.
The displayed $T$ is then itself a tangent vector to the cone of pure tensors at $e_0f_0\otimes Q$.

A tangent vector $\tau$ at a pure tensor $w=\bigotimes_jw_j$ is a sum over the legs $j$ of the tensors obtained from $w$ by replacing $w_j$ with another vector $w'_j$.
It is the first coefficient of the product curve $\bigotimes_j(w_j+zw'_j)=w+z\tau+\cdots$ in a parameter $z$.
So $\tau$ is the value at $z=0$ of the difference quotient of the pure points at $z$ and at zero, a polynomial family whose members for $z\ne 0$ have rank at most two.
Hence $\tau$ has border rank at most two, in every characteristic.
This proves the claim.
\end{proof}

\begin{corollary}\label{src:14.3:cor1}
If $\tR_{\kappa(\mathfrak p)}(T_{\mathfrak p})\le 2$ for every prime of $A$, then
\[
\tR_A(T)=\max_{\mathfrak p\in\Spec A}\tR_{\kappa(\mathfrak p)}(T_{\mathfrak p}).
\]
Equivalently, the formula holds whenever all flattening ranks of all the fibers $T_{\mathfrak p}$ are at most two, and both sides then equal the maximum of these flattening ranks.
\end{corollary}

\begin{proof}
Let $K$ be a field and $T$ a tensor over $K$.
The flattening ranks of $T$ bound its asymptotic rank from below, and they do not change under extension to an algebraic closure.
If they are all at most two, then by \cref{src:14.3:lem3} the geometric border rank of $T$ is at most two, and it is at most one if they are at most one, since a nonzero tensor with all flattenings of rank one is pure.
By \cref{src:3.8} the border rank bounds the asymptotic rank from above.
So through rank two the asymptotic rank over a field, the largest flattening rank and the geometric border rank coincide.
This shows that the two forms of the hypothesis are equivalent, and that the right side of the formula is the maximum of the flattening ranks.

Base change always gives the lower bound $\tR_A(T)\ge\tR_{\kappa(\mathfrak p)}(T_{\mathfrak p})$.
For the upper bound let $r\le 2$ be the right side.
If $r=0$, every fiber is zero, the entries of $T$ are nilpotent, and nil invariance (\cref{src:3.2}) gives $\tR_A(T)=0$.
If $r=1$, use \cref{src:3.11}.
If $r=2$, all geometric prime fibers have border rank at most two and \cref{src:14.3:thm1} gives $\tR_A(T)\le 2$.
\end{proof}

\subsection{Symmetric binary tensors}
\label{sec:src:14.4}

For symmetric tensors on a free module of rank two the proper model is a vector bundle over a projective space, and the criterion gives a formula for the asymptotic rank over every ring.
The parameter space is the projective space of binary forms $q$ of degree $r$.
The linear space attached to $q$ consists of the functionals that vanish on all multiples of $q$.
When $q$ has $r$ distinct roots, these are the combinations of the evaluations at the roots, and such combinations are the sums of $r$ pure powers.
No equations of the secant variety are needed.

\begin{definition}\label{src:14.4:def1}
Let $d\ge 2$.
A symmetric binary tensor of order $d$ over $A$ is a tensor in $(A^2)^{\otimes d}$ that is unchanged by permutations of the legs.
Its entry at an index in $\{0,1\}^d$ depends only on the number $j$ of indices equal to $1$, the second basis index.
We write $t_j$ for this entry and call $t_0,\dots,t_d$ the coefficients of the tensor.
For $0\le j\le d$ we put
\[
H_j(T)=(t_{a+b})_{0\le a\le j,\ 0\le b\le d-j},
\]
a matrix with $j+1$ rows and $d-j+1$ columns.
\end{definition}

The coefficients $t_j$ are entries of the tensor.
In positive characteristic this convention is not the convention of polynomial coefficients, which involves binomial multipliers.

The theorem says that the asymptotic rank of a symmetric binary tensor over any ring is the largest rank of a matrix $H_j$ over a residue field.

\begin{theorem}\label{src:14.4:thm1}
For every nonzero commutative ring $A$ and every symmetric binary tensor $T$ of order $d$ over $A$,
\[
\tR_A(T)=\max_{\mathfrak p\in\Spec A}\ \max_{0\le j\le d}\ \rank_{\kappa(\mathfrak p)}H_j(T_{\mathfrak p}).
\]
\end{theorem}

The lower bound holds because each $H_j$ is a flattening from which repeated rows and columns have been removed.
For the upper bound let $r$ be the right side.
A matrix $H_r$ of rank at most $r$ has a nonzero vector $q$ in its left kernel, and this places the tensor in the linear space that the model attaches to the form $q$.
So every fiber of the tensor lies in the image of the model, which is the closure of the set of sums of $r$ pure powers, and the criterion applies.

\begin{proof}
Step 1: the lower bound.
Let $K$ be a field and $1\le j\le d-1$.
The flattening of a symmetric binary tensor over $K$ that puts $j$ legs on one side has the entry $t_{|I|+|J|}$ at the row $I\in\{0,1\}^j$ and the column $J\in\{0,1\}^{d-j}$, where $|I|$ is the number of ones.
So it is obtained from $H_j$ by repeating rows and columns, each at least once, and the ranks are equal.
For $j=0$ and $j=d$ the matrix $H_j$ is a single row or column, and its rank is one unless the tensor is zero.
Flattening ranks bound the asymptotic rank over a field from below, and a nonzero tensor over a field has asymptotic rank at least one.
Base change to the residue fields gives the lower bound over $A$.
We establish the upper bound uniformly over rings.

\smallskip\noindent
Step 2: the parameterization.
Let $S_k=\Z[x,y]_k$ be the module of binary forms of degree $k$.
We identify the array of coefficients of a symmetric binary tensor with the functional on $S_d$ that sends the monomial $x^{d-j}y^j$ to $t_j$; this uses the monomial basis and no binomial coefficients.
The pure power $\lambda\,(a,b)^{\otimes d}$ has the coefficients $\lambda a^{d-j}b^j$, so it is $\lambda$ times the evaluation of forms at $(a,b)$.
Fix $1\le r\le d$, and parameterize the sums of $r$ pure powers by
\[
t_j=\sum_{i=1}^{r}\lambda_i a_i^{d-j}b_i^{j}.
\]
Let $U$ be the image ring of this parameterization in the polynomial ring $P$ on the parameters $\lambda_i,a_i,b_i$.
Over $P$ the universal tensor has rank at most $r$.

\smallskip\noindent
Step 3: the model.
There is a proper model for this parameterization.
Let $\PP(S_r)$ be the projective space over $\Z$ whose points are the nonzero binary forms of degree $r$ up to scaling.
Multiplication by the universal form is a map of vector bundles
\[
\mathcal O(-1)\otimes S_{d-r}\longrightarrow S_d\otimes\mathcal O .
\]
It has full column rank on every geometric fiber, because multiplication by a nonzero polynomial in a polynomial ring over a field is injective.
Its cokernel is therefore locally free of rank $r$, and the dual of the cokernel is a subbundle $\mathcal S$ of rank $r$ of the trivial bundle of functionals.
The fiber of $\mathcal S$ at a form $q$ consists of the functionals that vanish on $qS_{d-r}$.
Let $E$ be the total space of $\mathcal S$.
By \cref{src:14.3:rem1} it is smooth over $\Z$ with geometrically integral fibers, and proper over the affine space of functionals.

\smallskip\noindent
Step 4: the image.
Let $k$ be an algebraically closed field.
The forms with $r$ distinct projective roots are a dense open subset of $\PP(S_r)_k$.
For such a form $q$, the evaluations at its roots vanish on $qS_{d-r}$.
They are independent by polynomial interpolation, since $d\ge r-1$, so they form a basis of the fiber of $\mathcal S$ at $q$.
The vectors of this fiber are therefore the sums of $r$ pure powers at the roots of $q$, which is property (a) of \cref{src:14.3:lem1}.
The parameters with $r$ distinct projective points $(a_i:b_i)$ are dense in the parameter space, and the value at such a parameter lies in the fiber at the form with these roots, which is property (b).
By \cref{src:14.3:lem1}, each geometric fiber image of $E$ is the closure of the set of sums of $r$ pure powers; we call this closure the secant cone of pure powers.
The lemma also shows that $E$ maps properly and dominantly to $\Spec U$, and that the geometric fibers of the universal tensor lie in the secant cone.
A pure power is a pure tensor, so these fibers have geometric border rank at most $r$.
Thus \cref{src:14.3:prop1} gives $\tR_U(T)\le r$, and it gives $\tR_A(T)\le r$ for every symmetric binary tensor over $A$ whose geometric prime fibers belong to the secant cone of pure powers.
Tensor rank in the usual sense is meant throughout; the special parameterization is only used to bound it from above.

\smallskip\noindent
Step 5: the formula.
Now let $r$ be the right side of the asserted formula.
If $r=0$, all coefficients vanish modulo every prime, so they are nilpotent and a sufficiently large tensor power of $T$ is zero.
Otherwise $1\le r\le\lfloor d/2\rfloor+1\le d$, since $H_j$ has $j+1$ rows and $d-j+1$ columns.
At each geometric prime fiber the matrix $H_r$ has $r+1$ rows and rank at most $r$, so a nonzero vector $(q_0,\dots,q_r)$ belongs to its left kernel:
\[
\sum_{a=0}^{r}q_a\,t_{a+b}=0\qquad(0\le b\le d-r).
\]
For the form $q=\sum_a q_a x^{r-a}y^a\in S_r$ this says that the functional of the tensor vanishes on the products $q\cdot x^{d-r-b}y^b$, hence on $qS_{d-r}$.
So the tensor lies in the fiber of $\mathcal S$ at $q$, which is in the image of the model.
Thus all geometric prime fibers belong to the secant cone of pure powers, the upper bound applies with this same $r$, and the formula is proved.
\end{proof}

The same construction works on two surfaces, where the projective space of forms is replaced by a Hilbert scheme of points.
A pure power of order $d$ of a vector $v$ is a tensor $\lambda\,v^{\otimes d}$.
In the first family below the tensors are symmetric of order $d$ on a free module of rank three.
In the second they have $d_1+d_2$ legs of dimension two and are symmetric in the first $d_1$ legs and in the last $d_2$ legs, and the terms are the products $\lambda\,v^{\otimes d_1}\otimes w^{\otimes d_2}$.
In both families the secant cone is the closure of the set of sums of $r$ terms over an algebraically closed field.

\begin{proposition}\label{src:14.4:prop1}
The proper model criterion also applies, for arbitrary $r$, to the following two parameterizations:
\begin{enumerate}[label=(\alph*)]
\item sums of $r$ pure powers of vectors in $\Z^3$ of order $d\ge r-1$;
\item sums of $r$ products of binary pure powers in two sets of legs of sizes $d_1,d_2\ge r-1$.
\end{enumerate}
Consequently, when all geometric prime fibers of a tensor over $A$ belong to the indicated secant cone, the ordinary asymptotic rank of the tensor over $A$ is at most $r$.
\end{proposition}

\begin{proof}
Take $X=\PP^2$ with the line bundle $\mathcal O(d)$ in the first case, and $X=\PP^1\times\PP^1$ with the line bundle $\mathcal O(d_1,d_2)$ in the second.
As for binary tensors, an array of the given symmetry is a functional on the sections of the line bundle, which are the forms of degree $d$, or of bidegree $(d_1,d_2)$; a term of the parameterization is a multiple of the evaluation at a point of $X$.

Let $B$ be the relative Hilbert scheme of subschemes of length $r$ of $X$ over $\Z$.
For both surfaces it is smooth and proper over $\Z$ with geometrically integral fibers, by the relative plane theorem (\cref{src:A.1}).
In the second case one uses the product affine charts that contain each finite geometric support, as in Step 4 of the proof of \cref{src:14.3:thm1}.

Every geometric subscheme of length $r$ imposes $r$ independent evaluation conditions on the line bundle.
To see this, fit the support into an affine chart and trivialize the line bundle by a standard section that does not vanish on the chart.
The monomials of total degree at most $r-1$ in the affine coordinates span the quotient algebra of the subscheme.
The spans of the monomials of degree at most $m$ form an increasing filtration that starts in dimension one; it grows until it exhausts the algebra, because once two consecutive steps agree the span is stable under multiplication by the coordinates and the stabilization is permanent.
Each such monomial homogenizes to a section of the indicated degree or bidegree, because the degrees are at least $r-1$.

Thus the evaluation of sections on the universal subscheme is a surjection of vector bundles onto a bundle of rank $r$, and its dual is a subbundle $\mathcal S$ of rank $r$ of the constant bundle of functionals, the span of the subscheme.
Its total space is the required proper model.
The locus of $r$ distinct reduced points is dense in every geometric fiber of $B$ by the plane theorem.
At such a subscheme the fiber of $\mathcal S$ is spanned by the evaluations at its points, so its vectors are sums of $r$ terms, and the parameters with $r$ distinct points are dense in the parameter space.
By \cref{src:14.3:rem1,src:14.3:lem1} every geometric image of the model is the corresponding secant cone, and the hypotheses of \cref{src:14.3:prop1} hold.
The criterion gives the bound for every tensor whose geometric prime fibers belong to the secant cone.
\end{proof}

In these two further families we assert the upper bound only.
No equality with the ranks of unconstrained flattenings is claimed.

\subsection{Partially symmetric tensors of high degree}
\label{sec:src:14.5}

The models so far were smooth over $\Z$, because their bases were.
For more points on a variety of higher dimension the base will be the closure $H$ of the locus of distinct points in a Hilbert scheme, and we have no control of the singularities of $H$ away from that locus.
The criterion needs less than a normal scheme $E$: it is enough that $E$ be normal at the generic point of its fiber over each rational prime.
With this weaker form, the construction of \cref{src:14.4:prop1} extends from two surfaces to arbitrary products of projective spaces, for sums of at most seven terms.
The number seven comes from \cref{src:A.2}: every algebra of length at most seven over an algebraically closed field is smoothable, and this makes the fibers of $H$ irreducible.

\begin{proposition}\label{src:14.5:prop1}
In \cref{src:14.3:prop1} it suffices that $E$ be integral, of finite type over $\Z$, proper and dominant over the integral parameter image $\Spec U$, that every rational special fiber $E_p=E_{\F_p}$ be irreducible as a space, and that the local ring of $E$ at the generic point of $E_p$ be normal.
The other hypotheses of the criterion, which concern images, are unchanged.
\end{proposition}

\begin{proof}
Normalize $E$, and write $\widetilde E\to E$ for the normalization.
It is finite because $E$ is of finite type over $\Z$ (\cref{src:3.6}).
So $\widetilde E$ is a normal integral scheme of finite type over $\Z$ which is proper and surjective over $E$, and therefore proper and dominant over $\Spec U$.

Fix a rational prime $p$; its special fiber $E_p$ is irreducible, in particular not empty.
It has a unique generic point $\xi$, and $\xi$ has codimension one in $E$, because the coordinate rings of $E$ are domains without torsion over $\Z$ and the principal ideal theorem applies.
For the same reason, the generic point of each irreducible component of the special fiber of $\widetilde E$ has height one.
On affine charts such a point contracts to a point of height one of $E$, by the dimension formula of \cref{src:3.6}: the two domains have the same fraction field, and their residue extension at such points is finite because the normalization is finite.
A point of height one of $E$ that lies over $p$ is a generic point of $E_p$, so the contraction is $\xi$.
But the local ring of $E$ at $\xi$ is normal by hypothesis.
Normalization commutes with localization, so it is trivial over this local ring, and exactly one point of $\widetilde E$ lies over $\xi$.
Thus the special fiber of $\widetilde E$ has only that one irreducible component.

So $\widetilde E$ satisfies hypothesis (1) of \cref{src:14.3:prop1}.
Its fibers map onto those of $E$, so the geometric image closures are the same and hypothesis (2) holds for $\widetilde E$ when it holds for $E$.
Hypothesis (3) does not involve $E$.
The criterion in its original form applies to the normalized scheme.
\end{proof}

We turn to the tensors.
Let $X=\prod_{i=1}^{g}\PP^{n_i-1}_{\Z}$ and let $d_1,\dots,d_g$ be positive degrees.
We consider tensors over $A$ whose legs are grouped into $g$ blocks, the $i$th block consisting of $d_i$ copies of $A^{n_i}$, and which are symmetric under permutations of the legs within each block.
Examples are the terms $\lambda\,v_1^{\otimes d_1}\otimes\cdots\otimes v_g^{\otimes d_g}$ with a scalar $\lambda$ and vectors $v_i\in A^{n_i}$.
Up to the scalar, such a term is the image of the point $(v_1,\dots,v_g)$ of $X$ under the embedding of $X$ by the line bundle $\mathcal O_X(d_1,\dots,d_g)$.
The theorem bounds the asymptotic rank of a tensor whose geometric fibers are limits of sums of $r$ such terms, when $r\le 7$ and every block has at least $r-1$ legs.

\begin{theorem}\label{src:14.5:thm1}
Let $X=\prod_{i=1}^{g}\PP^{n_i-1}_{\Z}$, and use the product of Veronese embeddings of positive degrees $d_i$ followed by the Segre embedding; equivalently, use the line bundle $\mathcal O_X(d_1,\dots,d_g)$.
Fix $1\le r\le 7$ with $d_i\ge r-1$ for every $i$.
Consider tensors whose legs are grouped into $g$ blocks of $d_i$ identical spaces $A^{n_i}$ and which are symmetric under permutations within each block.
Suppose that over each geometric prime fiber the tensor belongs to the closure of sums of $r$ terms of the form
\[
\lambda\,v_1^{\otimes d_1}\otimes\cdots\otimes v_g^{\otimes d_g}.
\]
Then its ordinary asymptotic tensor rank over the nonzero commutative base ring $A$ is at most $r$.
There is no bound on any ambient dimension $n_i$ or on the number of blocks.
The same conclusion for arbitrary $r$ holds if $\dim X\le 2$.
\end{theorem}

\begin{remark}\label{src:14.5:rem1}
The symmetry convention concerns the entries of the tensor, which are invariant under the permutations of the legs within the blocks.
It does not concern polynomial coefficients multiplied by multinomial numbers.
In positive characteristic this distinction is needed to identify the coordinate space with the dual of the space of sections of the line bundle.
The hypothesis on the geometric fibers is a rank bound in the displayed partially symmetric parameterization.
It is not a hypothesis on unrestricted geometric border rank.
\end{remark}

The proof repeats that of \cref{src:14.4:prop1} with one change.
The base is the closure $H$ of the locus of $r$ distinct points in the Hilbert scheme of $X$, which is integral by construction.
By \cref{src:A.2} every subscheme of length at most seven is a limit of distinct points, so each fiber of $H$ fills the whole fiber of the Hilbert scheme and is irreducible.
Its generic point lies in the locus of distinct points, where $H$ is smooth over $\Z$, and \cref{src:14.5:prop1} applies.

\begin{proof}
Write $L=\mathcal O_X(d_1,\dots,d_g)$ and let $V=H^0(X,L)^*$.
The sections of $L$ are the forms of degree $d_i$ in the coordinates of each factor $i$.
A partially symmetric array defines the functional that sends a monomial to the entry at the corresponding indices, and so $V$ is the coordinate module of these arrays; a term $\lambda\,v_1^{\otimes d_1}\otimes\cdots\otimes v_g^{\otimes d_g}$ is $\lambda$ times the evaluation at $(v_1,\dots,v_g)$.
If $X$ is a point or $r=1$, the assertion is immediate from the pure case, \cref{src:14.3:thm1} with $r=1$.
We assume that $X$ is not a point and $r\ge 2$.
Let $P$ be the polynomial ring on the scalars and the entries of the vectors of $r$ terms, $T$ the sum of these terms, and $U\subseteq P$ the image ring; then $R_P(T)\le r$.

\smallskip\noindent
Step 1: the base $H$.
The relative Hilbert scheme $\Hilb^r(X/\Z)$ is projective.
Let $U^\circ$ denote its open subscheme of geometrically reduced subschemes, those that consist of $r$ distinct points; it is the locus where the universal subscheme is finite \'etale.
It is integral and smooth over $\Z$, with geometrically integral fibers.
The ordered configuration space, $X^r$ minus the pairwise diagonals, has these properties, and it maps onto $U^\circ$ as a finite \'etale torsor for the constant group of permutations of the $r$ points.
This remains a torsor in the characteristics that divide $r!$, since the points are distinct and a finite \'etale scheme can be ordered after an \'etale base change.
Let $H$ be the closure of $U^\circ$ in the relative Hilbert scheme, with the structure of a scheme-theoretic image.
It is integral, as the closure of an integral open subscheme with this structure, and it is proper over $\Z$.

\smallskip\noindent
Step 2: subschemes are limits of distinct points.
For $r\le 7$, \cref{src:A.2} shows that every algebra of length $r$ over an algebraically closed field $k$ is smoothable: its multiplication law lies in the closure of the laws of algebras isomorphic to $k^r$.
This assertion about laws implies smoothability inside $X_k$.
Let a subscheme of length $r$ of $X_k$ be given.
Choose an affine product chart that contains its entire finite support, by choosing in each projective factor a hyperplane that avoids the finitely many points.
On this chart the algebra of the subscheme is generated by the affine coordinates.
In a smoothing of the law, keep the vectors that represent these generators fixed in the basis, and restrict to the open set on which a chosen list of monomials in the generators remains a basis; the determinant that expresses this is nonzero at the original law.
On this open set the generators present each law as a quotient of the coordinate ring of the chart, and a law isomorphic to $k^r$ as the ring of $r$ distinct points.
This converts the smoothing of the law into one in the same affine chart, as in the comparison of the two notions of smoothability at the beginning of \cref{sec:src:A}.
Thus every geometric point of the full Hilbert scheme lies in the closure of the locus of distinct points of its own fiber.

For arbitrary $r$ and $\dim X\le 2$ the same statement follows from the theorem on the Hilbert scheme of the plane, \cref{src:A.1}, since a product affine chart that contains the support is an affine space of dimension at most two.
In dimension one the charts are those of monic polynomials in one variable, and a monic polynomial is a limit of polynomials with distinct roots.

\smallskip\noindent
Step 3: the fibers of $H$.
Every geometric special fiber of $H$ has an irreducible underlying space.
It is a closed subspace of the full fiber of the Hilbert scheme and it contains the locus of distinct points, which is dense in the full fiber by Step 2.
So it has the entire underlying space of that fiber, and this space is irreducible as the closure of the irreducible locus of distinct points.
In particular the generic point of each special fiber of $H$ belongs to the open subscheme $U^\circ$, which is smooth over $\Z$.

\smallskip\noindent
Step 4: the bundle and the model.
On $H$ consider the evaluation map from the global sections of $L$ to the vector bundle of rank $r$ given by their restriction to the universal subscheme, which is finite and flat of length $r$.
This map is surjective on every geometric fiber.
To see this, fit the finite support into a product affine chart as in Step 2 and trivialize $L$ by the corresponding product of coordinate sections, which does not vanish on the chart.
The quotient algebra of the subscheme is spanned by the monomials of total degree at most $r-1$ in the affine coordinates.
The spaces spanned by the monomials of degree at most $m$ start in dimension one and strictly increase until they exhaust the algebra, because a stabilization at any stage implies stability under multiplication by every coordinate and is therefore permanent.
These monomials all homogenize to sections of $L$, since each block has degree at least $r-1$.
So the restriction is surjective on geometric fibers, and the map of bundles is surjective, because a minor of full size is invertible near every point.
Dualizing gives a subbundle $\mathcal S$ of rank $r$ of the trivial bundle with fiber $V$.
Let $E$ be its total space.
It is a closed incidence in $H\times V$, so it is proper over the affine space $V$, and it is integral with irreducible geometric special fibers, because $H$ is.
The generic point of each special fiber of $E$ lies over $U^\circ$, where $E$ is smooth over $\Z$ and therefore normal.

\smallskip\noindent
Step 5: the image.
Let $k$ be an algebraically closed field.
At a subscheme of $r$ distinct points the fiber of $\mathcal S$ is the span of the evaluations at these points, which are the terms displayed in the theorem; so its vectors are values of the parameterization.
The locus of distinct points is dense in every fiber of $H$ over $k$, by Step 2.
The parameters whose vectors are nonzero and define $r$ distinct points of $X$ are dense in the parameter space, and their values lie in these fibers.
So \cref{src:14.3:lem1} applies with $B=H$.
Over every algebraically closed field the image of $E$ is the closure of the image of the partially symmetric parameterization with $r$ terms, the integral equations of the parameterization vanish on $E$, and $E$ maps properly and dominantly to the integral image closure $\Spec U$.
The geometric fibers of the universal tensor lie in these closures, and since the terms are pure tensors, they have geometric border rank at most $r$.

By Steps 3 and 4 the relaxed criterion, \cref{src:14.5:prop1}, applies to the universal partially symmetric tensor, which has rank at most $r$ over its polynomial parameter ring $P$.
Consequently $\tR_U(T)\le r$.
For a tensor over $A$ as in the theorem, the hypothesis on the geometric fibers makes the integral kernel equations hold in the reduced ring $A_{\mathrm{red}}$.
The universal bound specializes there, and nil invariance gives the conclusion over $A$.
\end{proof}

\subsection{The \texorpdfstring{$3\times 3\times 3$}{3x3x3} format}
\label{sec:src:14.6}

For tensors with three legs of dimension three, border rank four is one more case in which the fibers decide.
Here the route through equations is open, and no proper model is needed.
The closure of the set of tensors of rank at most four is a hypersurface, and its equation is the determinant $\Psi$ of a $9\times 9$ matrix built from the three slices of the tensor.
We show that $\Psi$ is irreducible over every algebraically closed field and that the sums of four pure tensors fill its zero set in every characteristic.
The kernel of the parameterization is then generated by $\Psi$ over $\Z$ and modulo every prime, which is the hypothesis of \cref{src:3.10}.
A Jacobian computation of the same kind with five terms shows that every tensor of this format has asymptotic rank at most five.

\begin{theorem}\label{src:14.6:thm1}
Let $A$ be any nonzero commutative ring.
Every $3\times 3\times 3$ tensor over $A$ has ordinary asymptotic rank at most five.
If every geometric prime fiber has geometric border rank at most four, the asymptotic rank over $A$ is at most four.
In conjunction with the integral descent for border rank at most three, \cref{src:14.3:thm1}, this implies in this format that
\[
\tR_A(T)\le\max_{\mathfrak p\in\Spec A}\underline{R}_{\,\overline{\kappa(\mathfrak p)}}(T_{\mathfrak p}),
\]
where $\underline{R}$ denotes geometric border rank.
The same assertion holds for formats with three legs each of dimension at most three, by padding and restriction.
\end{theorem}

\begin{remark}\label{src:14.6:rem1}
The bound is not an assertion that asymptotic rank and border rank coincide over fields.
\end{remark}

The proof uses two elementary facts, which we state separately because \cref{sec:src:14.7} uses them again.
The first is the argument by terms of least degree.
The second turns injectivity modulo every prime into additive purity, the hypothesis of \cref{src:2.5}.

\begin{lemma}\label{src:14.6:lem1}
Let $F$ be a field, and let $f_1,\dots,f_N\in F[z_1,\dots,z_N]$ be polynomials with zero constant terms whose linear parts are linearly independent.
Then the homomorphism $F[w_1,\dots,w_N]\to F[z_1,\dots,z_N]$ that sends $w_i$ to $f_i$ is injective; that is, $f_1,\dots,f_N$ are algebraically independent.
\end{lemma}

\begin{proof}
Let $G$ be a nonzero polynomial in the $w_i$, and let $G_0$ be its nonzero homogeneous component of least degree $e$.
Write $\ell_i$ for the linear part of $f_i$.
Then $G(f_1,\dots,f_N)$ is the sum of $G_0(\ell_1,\dots,\ell_N)$ and of terms of degree greater than $e$.
The forms $\ell_i$ are independent, so substituting them is an invertible linear change of variables and $G_0(\ell_1,\dots,\ell_N)\ne 0$.
So the least nonzero homogeneous component of $G$ remains nonzero after the substitution, and $G(f_1,\dots,f_N)\ne 0$.
\end{proof}

\begin{lemma}\label{src:14.6:lem2}
Let $R\subseteq S$ be rings whose additive groups are torsion-free, and suppose that $R/pR\to S/pS$ is injective for every prime number $p$.
Then $R\subseteq S$ is an additively pure inclusion, that is, pure as an inclusion of abelian groups.
In particular a finite system of linear equations with integer coefficients and right side in $R$ that is soluble in $S$ is soluble in $R$.
\end{lemma}

\begin{proof}
We begin with divisibility by prime powers.
Let $s\in S$ and let $N\ge 1$ be an integer with $Ns\in R$.
We show $s\in R$ by induction on the number of prime factors of $N$.
Write $N=pN'$ with a prime $p$.
The element $Ns$ of $R$ maps to zero in $S/pS$, so by hypothesis $Ns=pr'$ with $r'\in R$.
Since $S$ is torsion-free, $N's=r'$ lies in $R$, and the induction applies.

Now let $Cx=b$ be a system with an integer matrix $C$, a right side $b$ over $R$ and a solution $x$ over $S$.
The integer Smith normal form writes $C=M\Delta M'$ with invertible integer matrices $M,M'$ and a diagonal matrix $\Delta$.
The system becomes $\Delta x'=b'$ with $x'=M'x$ over $S$ and $b'=M^{-1}b$ over $R$.
Each of its equations reads $\delta_ix'_i=b'_i$ with a nonzero integer $\delta_i$, or $0=b'_i$.
In the first case $x'_i\in R$ by the first part of the proof.
Replacing the other entries of $x'$ by zero and applying $M'^{-1}$ gives a solution over $R$.

This descent of integer linear systems is purity as an inclusion of abelian groups.
By the cokernel argument of \cref{sec:src:2.2} it says that $G\otimes R\to G\otimes S$ is injective for every finitely presented abelian group $G$, and every abelian group is a direct limit of such groups.
\end{proof}

The proof of the theorem has three parts: the irreducibility of $\Psi$, the dimension of the image of the parameterization of rank four, and the bound five for all tensors.

\begin{proof}[Proof of \cref{src:14.6:thm1}]
Write the three $3\times 3$ slices of the generic tensor as $A_0,B_0,C_0$; the subscript distinguishes the first slice from the coefficient ring.
Form the block matrix
\[
M=\begin{pmatrix} 0 & A_0 & B_0\\ -A_0 & 0 & C_0\\ -B_0 & -C_0 & 0\end{pmatrix},
\qquad \Psi=\det M .
\]
So $\Psi$ is a form of degree nine with integer coefficients in the $27$ coordinates of the tensor.

\smallskip\noindent
Step 1: $\Psi$ vanishes on sums of four pure tensors.
When the tensor is pure, its slices are multiples $u_0N,u_1N,u_2N$ of one matrix $N$ of rank one, and the block matrix is the Kronecker product of $N$ with the scalar alternating $3\times 3$ matrix
\[
\begin{pmatrix} 0 & u_0 & u_1\\ -u_0 & 0 & u_2\\ -u_1 & -u_2 & 0\end{pmatrix}.
\]
The determinant of this alternating matrix is $-u_0u_1u_2+u_0u_1u_2=0$, so its rank is at most two, and the rank of $M$ is at most two, in every characteristic.
The matrix $M$ depends linearly on the tensor.
For a sum of four pure tensors it has rank at most eight, and its determinant is zero.
Thus $\Psi$ vanishes on the parameterization by sums of four pure tensors, integrally and in every characteristic.
We establish that its ideal is the full kernel in every characteristic, by proving irreducibility and the required dimension of the image directly.

\smallskip\noindent
Step 2: irreducibility of the determinant of a commutator.
Work over an algebraically closed field $k$ of arbitrary characteristic.
For generic $3\times 3$ matrices $X,Y$, whose entries are independent variables, the polynomial $\det[X,Y]$ is irreducible.
Indeed, over an algebraic closure of the function field $k(X)$ the generic $X$ diagonalizes with distinct eigenvalues $x_1,x_2,x_3$.
After the corresponding invertible linear substitution in $Y$, the commutator has the entries $(x_i-x_j)y_{ij}$, and its determinant is
\[
(x_1-x_2)(x_2-x_3)(x_3-x_1)\,\bigl(y_{12}y_{23}y_{31}-y_{13}y_{21}y_{32}\bigr),
\]
a nonzero scalar multiple of the binomial $y_{12}y_{23}y_{31}-y_{13}y_{21}y_{32}$.
This binomial is irreducible over any field.
Regard it as a linear polynomial in $y_{12}$; its coefficient and its constant term have disjoint variable support, so it is primitive, and the Gauss lemma for polynomials applies.
It follows that the generic commutator determinant is irreducible over $k(X)$ as a polynomial in the entries of $Y$.

It has no nonconstant content in $k[X]$.
Suppose an irreducible polynomial in the entries of $X$ divided every coefficient with respect to $Y$.
At every matrix $X$ with three distinct eigenvalues, the same diagonal calculation gives a nonzero polynomial in $Y$.
So the hypersurface of the divisor would consist entirely of matrices with a repeated eigenvalue.
The locus of matrices with a repeated eigenvalue is an irreducible hypersurface, as a set, in every characteristic.
To verify this, we use that it is the zero locus of the discriminant of the characteristic polynomial, which is not zero, so its components all have dimension eight.
The family of conjugates of $J_2(\lambda)\oplus(\mu)$ with $\lambda\ne\mu$, a Jordan block of size two and a block of size one, has an irreducible closure of dimension eight: the centralizer has dimension three, and there are two eigenvalue parameters.
All other Jordan types with a repeated eigenvalue have dimension at most seven.
The diagonalizable type with a double eigenvalue has a centralizer of dimension five and two eigenvalue parameters.
The Jordan block with a triple eigenvalue has a centralizer of dimension three and one eigenvalue parameter.
The remaining types with a triple eigenvalue have larger centralizers.
Hence the first irreducible family is dense in the locus, which proves the assertion, and the hypersurface of the divisor would be the whole locus.
But the matrix $X$ with a repeated eigenvalue and the test matrix $Y$ given by
\[
X=\begin{pmatrix} 0&1&0\\ 0&0&0\\ 0&0&1\end{pmatrix},
\qquad
Y=\begin{pmatrix} 0&0&0\\ 1&0&1\\ 0&1&0\end{pmatrix}
\]
have $\det[X,Y]=1$ in every characteristic.
This rules out that hypersurface as a divisor of the content.
Thus the determinant is primitive over $k[X]$, and Gauss's lemma proves its irreducibility in $k[X,Y]$.

\smallskip\noindent
Step 3: irreducibility of $\Psi$.
On the open set $\det A_0\ne 0$ put $X=A_0^{-1}B_0$ and $Y=A_0^{-1}C_0$.
Multiplying the three block rows of $M$ by $A_0^{-1}$ gives
\[
\begin{pmatrix} 0 & I & X\\ -I & 0 & Y\\ -X & -Y & 0\end{pmatrix},
\]
whose upper left block of size six is invertible with determinant one.
The Schur complement of this block is
\[
\begin{pmatrix} X & Y\end{pmatrix}\begin{pmatrix} 0 & -I\\ I & 0\end{pmatrix}\begin{pmatrix} X\\ Y\end{pmatrix}=-XY+YX=-[X,Y],
\]
and therefore
\[
\Psi=-(\det A_0)^{3}\det[X,Y].
\]
The sign is immaterial.
The change of coordinates to $A_0,X,Y$ is invertible on this localization.
Thus $\Psi$ is irreducible there up to a unit, by Step 2: an irreducible polynomial of $k[X,Y]$ remains prime after the independent entries of $A_0$ are adjoined and their determinant is inverted.

Nor does $\det A_0$ divide $\Psi$ before localization.
Permuting the second and third block indices of $M$ exchanges $A_0$ and $B_0$ and replaces $C_0$ by $-C_0$, so the formula above holds, up to sign, with $B_0$ in place of the invertible first slice.
Take $B_0=I$, and let $A_0$ be singular and diagonal with the three distinct eigenvalues $(0,1,\lambda)$, for some $\lambda\ne 0,1$.
Choose $C_0$ supported on the directed cycle of length three.
The diagonal commutator calculation of Step 2 is nonzero, so $\Psi$ does not vanish at this tensor, although $\det A_0$ does.

The generic determinant $\det A_0$ is irreducible.
Its zero set, the variety of matrices of rank at most two, is irreducible as the closure of the image of its parameterization by products of two factors, and the determinant has a simple zero at a diagonal matrix of rank two.
Since the polynomial ring is a unique factorization domain, the localization could hide only powers of this determinant.
We have ruled those out.
This proves that $\Psi$ is irreducible in the original polynomial ring over every algebraically closed field.

\smallskip\noindent
Step 4: the dimension of the image of rank four.
Evaluate the differential of the parameterization by sums of four pure tensors at the following four terms:
\[
e_0\otimes e_0\otimes e_0,\quad e_1\otimes e_1\otimes e_1,\quad e_2\otimes e_2\otimes e_2,\quad (e_0+e_1+e_2)^{\otimes 3}.
\]
The tangent directions from the first three points span $21$ distinct standard tensor coordinates, namely the three disjoint Hamming balls of radius one about the constant words.
The remaining six coordinates are the permutations of $(0,1,2)$.
On these six coordinates the derivatives from the fourth point are the indicator vectors for each position and value, that is, of the sets of permutations with a given value at a given position.
Their span has dimension five over every field.
A vector in the left kernel, indexed by the six permutations, must have weights adding to zero on each pair of permutations that differ by a transposition, since such a pair is given by fixing the remaining position and its value.
The transposition graph of the six permutations is connected and bipartite.
So the left kernel consists of the multiples of the sign vector, all of whose entries equal one in characteristic two.
Its dimension is one in every characteristic.
Therefore the differential has rank $26$ at the displayed parameter point.

The image closure has dimension at least $26$ in every characteristic.
For an elementary justification that avoids any issue of separability, select $26$ input parameters and $26$ output coordinates with a nonsingular minor of the differential, specialize the other inputs, and translate the selected input point and the output point to zero.
The linear parts of the output coordinates are then independent, and \cref{src:14.6:lem1} shows that these output coordinate functions are algebraically independent.
The closure of the image of rank four is irreducible.
By Step 1 it is contained in the hypersurface $\Psi=0$, which by Step 3 is irreducible of dimension $26$.
So it is that hypersurface.

\smallskip\noindent
Step 5: the kernel, and the descent for rank four.
Let $\phi\colon\Z[X]\to\Z[Y]$ be the parameterization by sums of four pure tensors, with kernel $I$.
Over an algebraically closed field the kernel of the parameterization is the ideal of the closure of its image, and by Step 4 and the irreducibility of $\Psi$ this ideal is generated by $\Psi$.
The integral polynomial $\Psi$ is primitive, since it is nonzero after reduction in every characteristic, by the commutator calculation with distinct eigenvalues.
The integral kernel is the principal ideal $(\Psi)$: over $\Q$ this follows from the result on the hypersurface, and a primitive integer polynomial that generates a principal ideal over the rationals generates its intersection with the integer polynomial ring, by Gauss's lemma.
After reduction modulo any prime $p$, the kernel $I_p$ of the parameterization is again the ideal generated by $\Psi$, by the same proof.
Here we use that the extension from a prime field to its algebraic closure is faithfully flat on vector spaces, so that kernels commute with it.
Thus the hypothesis of kernel stability in \cref{src:3.10} holds in every degree.
That theorem proves the descent for rank four over every base: a tensor whose geometric prime fibers have border rank at most four has asymptotic rank at most four.

\smallskip\noindent
Step 6: the bound five for all tensors.
Add to the preceding four parameter points a fifth term, the pure coordinate tensor $e_0\otimes e_1\otimes e_2$.
Its own coordinate direction is among its tangent directions.
It lies outside the subspace of dimension $26$ obtained in Step 4, because on the remaining six coordinates it pairs nontrivially with the sign vector, also in characteristic two.
So the differential of the parameterization with five terms has full rank $27$ over every field.
As in Step 4, select over a given field $27$ parameters with a nonsingular minor, specialize the others and translate.
By \cref{src:14.6:lem1} the specialized coordinate map is injective, hence the full polynomial coordinate map is injective over every prime field and over $\Q$.
By \cref{src:14.6:lem2} it is consequently an additively pure inclusion of the polynomial ring $\Z[X]$ of the coordinates of the universal tensor into the parameter ring.
The universal tensor has rank at most five over the parameter ring.
\Cref{src:2.5} descends the bound five for its asymptotic rank to $\Z[X]$, and specialization gives it over every coefficient ring.

\smallskip\noindent
Step 7: the bound by border ranks.
Let $b$ be the largest geometric border rank of a fiber of $T$.
If $b=0$, the entries of $T$ are nilpotent and $\tR_A(T)=0$ by nil invariance.
If $1\le b\le 3$, use \cref{src:14.3:thm1}; if $b=4$, use Step 5; and if $b\ge 5$, use Step 6.
A tensor with three legs of dimension at most three becomes a $3\times 3\times 3$ tensor by padding with zeros, and it is recovered by restriction.
Neither operation changes the ranks of the powers or the border ranks of the fibers, so the same assertions hold for these formats.
\end{proof}

\subsection{Universal bounds from Hamming coverings}
\label{sec:src:14.7}

The bound five for $3\times 3\times 3$ tensors came from one computation: at an integer point of the parameter space, the differential of the parameterization by sums of five pure tensors has full rank over every field.
By \cref{src:14.6:lem1,src:14.6:lem2} such a point makes the parameterization an additively pure inclusion, and \cref{src:2.5} then bounds the asymptotic rank of every tensor of the format, over every ring, by the number of terms.
So additive purity also gives explicit uniform bounds, independent of the characteristic of the base, whenever a construction in coordinates makes a rank parameterization dominant in every characteristic.
Coordinate tensors placed at the words of a covering code are such a construction.

A word is a tuple $u=(u_1,\dots,u_d)$ with $u_i\in[n_i]=\{1,\dots,n_i\}$; the words index the coordinates of the format $n_1\times\cdots\times n_d$.
The ball of radius one about a word consists of the words that differ from it in at most one position.
The theorem bounds the asymptotic rank of all tensors of a format by the size of any set of words whose balls of radius one cover all words.

\begin{theorem}\label{src:14.7:thm1}
Let $n_1,\dots,n_d$ be positive integer leg dimensions, and let $\mathcal C\subseteq\prod_i[n_i]$ be a Hamming covering of radius one: every coordinate tuple differs from some member of $\mathcal C$ in at most one coordinate.
Then every tensor $T\in\bigotimes_iA^{n_i}$ over any nonzero commutative ring $A$ satisfies
\[
\tR_A(T)\le\abs{\mathcal C}.
\]
\end{theorem}

\begin{proof}
Write $r=\abs{\mathcal C}$.
In the parameterization by sums of $r$ pure tensors, with one term for each word of $\mathcal C$, specialize the vector that belongs to the word $c\in\mathcal C$ in leg $i$ to the coordinate vector $e_{c_i}$.
Perturbations of that vector in leg $i$ produce, to first order, the coordinate tensors indexed by the words that differ from $c$ only in leg $i$, including $c$ itself: the derivative with respect to the $j$th entry of the vector is the coordinate tensor at the word obtained from $c$ by replacing $c_i$ with $j$.
By the covering property every word arises in this way.
Thus for every coordinate tuple $u$ one can choose a scalar parameter whose derivative is the standard coordinate vector indexed by $u$.
The chosen parameters are distinct for distinct $u$, because the derivative of any one parameter at this specialization is a single coordinate vector.

Fix all other parameters at the indicated integer values.
Translate the selected parameters to variables centered at this specialization, and translate the output coordinates by their values there.
The resulting polynomial map over $\Z$ has zero constant terms, and its linear terms are the independent selected variables.
Over every field the map on polynomial coordinate rings is injective, by \cref{src:14.6:lem1}: the nonzero homogeneous component of least degree of any polynomial in the translated output variables remains that same nonzero component after substitution into these linear terms.
Translating back, the full parameterization of rank $r$ induces an integral injection
\[
\Z\Bigl[X_u : u\in\prod_i[n_i]\Bigr]\longrightarrow\Z[\text{parameters of the pure factors}]
\]
which remains injective modulo each prime.
Both rings are torsion-free, so this is an additively pure inclusion, by divisibility by prime powers and the integer Smith form (\cref{src:14.6:lem2}).
The universal tensor over the polynomial source, whose entries are the variables $X_u$, has rank at most $r$ over the target.
\Cref{src:2.5} therefore bounds its asymptotic rank over the source by $r$.
Specializing the universal tensor coordinates to the entries of any tensor over $A$ proves the claim.
\end{proof}

A covering is smallest when the balls of radius one about its words are disjoint; it is then called a perfect code, and its size is the number of all words divided by the size of a ball.
Perfect codes exist for the lengths in the next corollary.
The geometric generic border rank of a format over a field is the least $r$ for which the sums of $r$ pure tensors are Zariski dense in the space of all tensors over an algebraic closure.

\begin{corollary}\label{src:14.7:cor1}
Let $q$ be a prime power (not necessarily the characteristic of $A$).
If $d=(q^k-1)/(q-1)$ for some integer $k\ge 1$, then every $q\times\cdots\times q$ tensor of order $d$ over every nonzero commutative ring $A$ satisfies
\[
\tR_A(T)\le\frac{q^{d}}{1+d(q-1)}.
\]
This number equals the geometric generic border rank of that format over every field.
For every other positive length $d$, one still has
\[
\tR_A(T)\le q^{d-k},\qquad k=\max\{j\ge 1:(q^{j}-1)/(q-1)\le d\},
\]
which is strictly less than $q\,q^{d}/(1+d(q-1))$.
\end{corollary}

\begin{proof}
Label the indices of each leg by the elements of the alphabet $\F_q$.
Let the parity-check matrix have one nonzero column from each of the one-dimensional subspaces of $\F_q^k$; it has $k$ rows, $d$ columns and rank $k$.
Its kernel has size $q^{d-k}$.
The syndrome of a word is its image under the matrix.
Every nonzero syndrome is a nonzero scalar multiple of exactly one of the selected column representatives, so changing that coordinate of the word gives a word of the kernel.
Thus this code is a Hamming covering of radius one, and since $1+d(q-1)=q^{k}$ it has size $q^{d}/(1+d(q-1))$.
The alphabet is only used to label coordinate indices; \cref{src:14.7:thm1} works over an unrelated coefficient ring in any characteristic.

The cone of pure tensors over a field has dimension $1+d(q-1)$.
So a sum of fewer than $q^{d}/(1+d(q-1))$ pure tensors cannot have dense image in the space of tensors, which has dimension $q^d$.
The argument with the full Jacobian in the proof of the theorem proves density at the displayed size.
Hence the statement about the generic border rank; it is not a claim that the asymptotic rank of a generic tensor equals this number.

For an arbitrary length $d$, let $d_0=(q^{k}-1)/(q-1)$ be the largest length of this form that is at most $d$.
Append all words of length $d-d_0$ as suffixes to the words of the perfect code of length $d_0$.
This is a covering of radius one of cardinality $q^{d-k}$.
Maximality of $k$ gives $1+d(q-1)<q^{k+1}$, and the final bound follows.
\end{proof}

For legs of arbitrary dimensions a random set of words gives a covering whose size is within the factor $1+\log B$ of the number $D/B$ of words divided by the size of a ball.

\begin{corollary}\label{src:14.7:cor2}
Let $n_1,\dots,n_d$ be arbitrary leg dimensions, and put $D=\prod_i n_i$ and $B=1+\sum_i(n_i-1)$.
Then every tensor of this format over every nonzero commutative ring $A$ satisfies the universal bound
\[
\tR_A(T)\le\left\lceil D\,\frac{1+\log B}{B}\right\rceil ,
\]
where the logarithm is natural.
\end{corollary}

\begin{proof}
Every ball of radius one has size $B$.
Independently select each possible center with probability $(\log B)/B$, and then add each word that is left uncovered.
The result is a covering of radius one.
A word is left uncovered when none of the $B$ words of its ball is selected, and this has probability $(1-(\log B)/B)^{B}\le e^{-\log B}=1/B$.
So the expected cardinality of the resulting covering is at most
\[
D\,\frac{\log B}{B}+D\bigl(1-(\log B)/B\bigr)^{B}\le D\,\frac{1+\log B}{B}.
\]
Some covering is no larger than the expectation, and \cref{src:14.7:thm1} gives the bound.
The covering argument is purely combinatorial and needs no field structure on the alphabets.
\end{proof}

\section{Multiplication in finite free algebras with smoothable fibers}
\label{sec:src:4}

\Cref{sec:src:3,sec:src:14.3} were about general tensors.
This section applies their tools to one family of tensors, the multiplication tensors of algebras.
Let $C$ be a commutative algebra over a ring $A$ that is free of rank $r$ as an $A$-module.
The product of two elements of $C$ is a bilinear map, hence a tensor of order three, and its rank is the number of multiplications in $A$ that a bilinear algorithm for multiplying in $C$ needs.
We show in \eqref{eq:src:4.1} that the asymptotic rank of this tensor is at least $r$ for every such algebra.
For the split algebra $A^{r}$, in which elements are multiplied coordinate by coordinate, it is equal to $r$.
The question of this section is for which algebras the value $r$ is attained.

Over an algebraically closed field there is a geometric reason for the bound $r$.
An algebra of dimension $r$ is called smoothable if it is a limit of algebras isomorphic to the split algebra.
Its multiplication tensor is then a limit of tensors of rank $r$, and \cref{src:3.8} turns this into the bound $r$ on the asymptotic rank.
Over a ring the argument is not available as it stands.
An algebra over $\Z$, for instance, has a fiber in every characteristic, and each fiber may be a limit of split algebras by a degeneration that exists in that characteristic only.
It is not legitimate to choose a separate smoothing in each characteristic and to regard these smoothings as a single algorithm over the ring.
What is needed is one family over $\Z$.
The geometric object that matters is the closure, over $\Z$ itself, of the set of split multiplication laws.

We call this closure $X_r$ and its coordinate ring $U_r$.
The section has four parts.
Firstly, a criterion: if the fiber of $X_r$ over every prime number is irreducible, then the bounded saturation of \cref{src:3.9} holds for $U_r$, and every algebra that is free of rank $r$ over any ring and has smoothable geometric fibers has asymptotic multiplication rank $r$ (\cref{src:4.1}).
Secondly, a count of dimensions that verifies the hypothesis of the criterion (\cref{src:4.2}).
Thirdly, the case of rank at most ten, where the hypothesis is verified with the computations of \cref{sec:src:A,sec:src:B} (\cref{src:4.3}).
Fourthly, two families of algebras of unbounded rank that are treated directly: algebras whose fibers are generated by two elements (\cref{src:4.4}), and quotients of polynomial rings by monomial ideals, for which we also give explicit identities over the integers (\cref{src:4.5}).
\Cref{sec:src:14.8,sec:src:15} continue with further classes of algebras of arbitrary rank.

In this section an algebra is commutative and associative and has a unit, and the base ring $A$ is nonzero.

\subsection{Multiplication tensors and smoothable algebras}
\label{sec:src:4.1}

The objects of this section are the multiplication tensors of a finite free algebra.
We define them, show that their asymptotic rank is at least the rank of the algebra, and make precise what it means that an algebra is a limit of split algebras.

Fix an integer $r\ge 1$ and a finite free commutative associative unital $A$-algebra $C$ of rank $r$.
For a fixed order $m\ge 3$ let $M_C^{(m)}$ denote the tensor of the multiplication map with $m-1$ inputs,
\[
C^{\otimes_A(m-1)}\longrightarrow C,\qquad x_1\otimes\cdots\otimes x_{m-1}\longmapsto x_1\cdots x_{m-1}.
\]
Thus the $m-1$ input legs are copies of the dual free module of $C$, and the output leg is $C$.
In a basis of $C$ the entries of $M_C^{(m)}$ are the coordinates of the products of $m-1$ basis elements.
A change of basis acts on the legs by invertible maps, so the rank and the asymptotic rank of $M_C^{(m)}$ do not depend on the basis.
For the split algebra $A^{r}$ with its basis of idempotents $\epsilon_1,\dots,\epsilon_r$ and the dual basis $\epsilon_1^{*},\dots,\epsilon_r^{*}$ we have
\[
M_{A^{r}}^{(m)}=\sum_{i=1}^{r}\epsilon_i^{*}\otimes\cdots\otimes\epsilon_i^{*}\otimes\epsilon_i ,
\]
a sum of $r$ pure tensors.
No algebra of rank $r$ does better asymptotically: the rank $r$ is a lower bound for the asymptotic rank of the multiplication tensor over every base.

\begin{lemma}\label{src:4.1:lem1}
For every finite free algebra $C$ of rank $r$ over a nonzero ring $A$ and every $m\ge 3$,
\begin{equation}\label{eq:src:4.1}
\tR_A\bigl(M_C^{(m)}\bigr)\ge r.
\end{equation}
\end{lemma}

\begin{proof}
Let $\kappa$ be a residue field of $A$.
Over $\kappa$, fixing all but one input to the unit yields the identity map on the vector space $C\otimes_A\kappa$ of dimension $r$.
Consider the matrix flattening of $M_C^{(m)}$ that separates one input leg from all the other legs.
It is the linear map that sends $x$ to the multilinear map $(x_2,\dots,x_{m-1})\mapsto x\,x_2\cdots x_{m-1}$, and it is injective, because the value of this multilinear map at $x_2=\dots=x_{m-1}=1$ is $x$.
So the flattening has rank $r$ over $\kappa$; its rank is also at most the dimension $r$ of the selected input leg.
The same flattening of the $N$-th tensor power is the $N$-th Kronecker power of this matrix and has rank $r^{N}$.
Over a field the rank of a tensor is at least the rank of each of its flattenings, and base change from $A$ to $\kappa$ does not increase the rank.
Hence the $N$-th power of $M_C^{(m)}$ has rank at least $r^{N}$ over $A$ for every $N$.
\end{proof}

To speak of limits of algebras we put all algebras of rank $r$ on the same free module and let the multiplication vary.
Let $r\ge 2$.
A law of rank $r$ over a ring $B$ is a commutative associative multiplication on the free $B$-module with ordered basis $e_0,e_1,\dots,e_{r-1}$ for which $e_0=1$ is the unit.
A law is given by its structure constants, the coefficients $c_{ij}^{l}\in B$ of the products of the nonunit basis elements,
\[
e_ie_j=\sum_{l=0}^{r-1}c_{ij}^{l}\,e_l\qquad(1\le i\le j\le r-1);
\]
the products with $e_0$ are prescribed.
The structure constants of a law satisfy the polynomial equations that say that the multiplication is associative.
We write $H_r$ for the finitely presented ring over $\Z$ of such laws: its variables are the coefficients $c_{ij}^{l}$ of the unordered products of the nonunit basis elements, and its equations are the coefficients of associativity.
Put $\mathcal H_r=\Spec H_r$.
A law over $B$ is the same thing as a ring map $H_r\to B$, and the identity map of $H_r$ is the universal law.
For a field $K$ the set $\mathcal H_r(K)$ of laws over $K$ is a Zariski closed subset of an affine space.
The entries of the multiplication tensor of a law are polynomials with integer coefficients in its structure constants, since a multiplication of higher arity is polynomial in the binary structure constants.

An algebra that is free of rank $r$ over $B$ and has a basis whose first element is the unit gives a law.
A second such basis gives a law in the same orbit of the group of changes of basis that fix $e_0$.

\begin{definition}\label{src:4.1:def1}
Let $K$ be an algebraically closed field.
A law over $K$ is split if its algebra is isomorphic to $K^{r}$.
An algebra of dimension $r$ over $K$ is smoothable if its multiplication law, in a basis with first element the unit, belongs to the Zariski closure of the split laws in $\mathcal H_r(K)$.
\end{definition}

The definition is independent of the basis, because a change of basis that fixes the unit maps split laws to split laws and therefore preserves their closure.
For $r=1$ the only algebra is $K$, and it is smoothable.
The dimension of an algebra over a field is also called its length.
The word smoothable comes from geometry: the spectrum of an algebra of length $r$ consists of $r$ points counted with multiplicity, the spectrum of the split algebra consists of $r$ distinct points, and a smoothable algebra can be deformed into $r$ distinct points.
The smallest example is $K[x]/(x^{2})$, with the law $e_1^{2}=0$.
For $\epsilon\ne 0$ the law $e_1^{2}=\epsilon e_1$ is split, since $K[x]/(x^{2}-\epsilon x)$ is isomorphic to $K\times K$, and the law $e_1^{2}=0$ lies in the closure of these laws.

A geometric prime fiber of an algebra over $A$ is obtained by extension of scalars to an algebraic closure of a residue field $\kappa(\mathfrak p)$.
When $\mathfrak p$ is a maximal ideal we speak of a geometric maximal fiber.
The next lemma is the reason why smoothable algebras have the smallest possible asymptotic multiplication rank over a field.

\begin{lemma}\label{src:4.1:lem2}
Let $C$ be a smoothable algebra of length $r$ over an algebraically closed field $K$.
Then $M_C^{(m)}$ has geometric border rank at most $r$ for every fixed order $m$, and $\tR_K(M_C^{(m)})=r$.
\end{lemma}

\begin{proof}
The map that sends a law to its multiplication tensor of order $m$ is given by polynomials, so the inverse image of a Zariski closed set of tensors is a closed set of laws.
The multiplication tensor of a split law has rank $r$.
So the inverse image of the closed set of tensors of border rank at most $r$ is a closed set that contains the split laws, and hence their closure.
This is the statement about border rank.
\Cref{src:3.8} gives $\tR_K(M_C^{(m)})\le r$, and \eqref{eq:src:4.1} gives equality.
\end{proof}

This deduction, by itself, does not give the asymptotic rank over a ring $A$ for an algebra whose geometric fibers are all smoothable.

\subsection{The split laws over the integers}

We now build the family of all split laws over $\Z$ and its closure.
A split law is the coordinatewise multiplication of $K^{r}$ written in a basis whose first element is the unit $(1,\dots,1)$.
It is therefore given by an invertible matrix whose columns are the basis vectors and whose first column consists of ones.
Let $M$ be an $r\times r$ matrix with first column all one and with independent indeterminates $M_{ij}$ in the other columns.
Set
\[
P_r=\Z\bigl[M_{ij}:j>0,\ \det(M)^{-1}\bigr],\qquad U_r=\im(H_r\longrightarrow P_r),\qquad X_r=\Spec U_r .
\]
The homomorphism $H_r\to P_r$ transports coordinatewise multiplication by the invertible matrix $M$.
In detail, the columns $e_0,\dots,e_{r-1}$ of $M$ are a basis of the free module $P_r^{\,r}$, the column $e_0$ is the unit for coordinatewise multiplication, and the homomorphism sends the variable $c_{ij}^{l}$ to the coefficient of $e_l$ when the coordinatewise product of $e_i$ and $e_j$ is written in this basis.

The three objects have the following meaning.
The ring $P_r$ is the ring of functions on the space of parameters of split laws.
The ring $U_r$ is the subring of $P_r$ generated by the structure constants of the universal split law.
The scheme $X_r$ is the closed subscheme of $\mathcal H_r$ defined by the kernel of $H_r\to P_r$, that is, by all the polynomial relations with integer coefficients that hold between the structure constants of split laws.
We call $X_r$ the scheme of split laws over $\Z$.
It contains more than the split laws: it is the closure of their image, taken over $\Z$.

The reason to consider $U_r$ is the following.
An algebra over a ring $A$ with a basis that starts with the unit is a ring map $H_r\to A$.
If this map factors through $U_r$, the multiplication tensor of the algebra is the image of the universal multiplication tensor over $U_r$, and a bound on the asymptotic rank over $U_r$ passes to the algebra.
Over $P_r$ the universal multiplication tensor has rank $r$, because there the law is split.
So we are in the setting of \cref{src:3.9}, with $U=U_r$ and $P=P_r$, and the task is to verify its hypotheses.

The ring $P_r$ is a normal domain of finite type over $\Z$, as a localization of a polynomial ring.
Its reduction at every rational prime $p$ is a domain.
Indeed, the determinant polynomial $\det M$ is nonzero after reduction modulo $p$, since an integral matrix with first column all one and determinant one exists; an example is the lower triangular matrix with all entries on and below the diagonal equal to one.
The ring $U_r$ is a domain, as a subring of $P_r$.

For a field $K$ let $S_r(K)$ denote the closure in $\mathcal H_r(K)$ of the orbit of split laws.
For an algebraically closed $K$ it is the set of smoothable laws.
The group of changes of basis of the underlying space of dimension $r$ that preserve the unit has dimension
\begin{equation}\label{eq:src:4.2}
d_r=r(r-1).
\end{equation}
The stabilizer of a split law in this group is the finite group that permutes the $r$ primitive idempotents.
So over an algebraically closed field the split laws form one orbit of dimension $d_r$, and every field split closure $S_r(K)$ is irreducible of dimension $d_r$.

The fiber of $X_r$ over the generic point of $\Spec\Z$, in characteristic zero, is the split closure.
For a prime number $p$ we call $\Spec(U_r/pU_r)$ the special fiber of $X_r$ at $p$, and its extension to an algebraic closure $\overline{\F_p}$ the geometric special fiber.
In every characteristic $p$ the geometric special fiber of $X_r$ contains $S_r(\overline{\F_p})$, because the integral equations of $X_r$ vanish on every split parameter.
A priori it can have additional components.
The reason is the one met before \cref{src:3.10}: the kernel of the integer parameter map $H_r\to P_r$, reduced modulo $p$, need not equal the kernel of the reduced map.
An additional component would consist of laws in characteristic $p$ that satisfy every integral relation of split laws without being limits of split laws in characteristic $p$.

\subsection{The criterion}

The theorem below says that the additional components are the only obstacle.
If the special fiber of $X_r$ is irreducible for every prime, then $U_r$ has bounded saturation in $P_r$, and every finite free algebra with smoothable geometric fibers, over any ring, has asymptotic multiplication rank $r$.
The ring $U_r$ was defined for $r\ge 2$.
For $r=1$ the last two assertions of the theorem hold trivially, as the end of the proof shows.

\begin{theorem}\label{src:4.1}
Suppose that every rational special fiber $U_r/pU_r$ has irreducible underlying space.
Then its geometric underlying space is the field split closure $S_r(\overline{\F_p})$.
The saturation of $U_r$ in $P_r$ is bounded: there is an integer $D\ge 1$, independent of the power, with
\begin{equation}\label{eq:src:4.3}
D\bigl(P_r\cap(U_r)_{\Q}\bigr)\subset U_r .
\end{equation}
Consequently, for every nonzero base ring $A$ and every finite free commutative associative unital algebra $C$ of rank $r$ over $A$ whose geometric prime fibers are smoothable,
\[
\tR_A\bigl(M_C^{(m)}\bigr)=r\qquad(m\ge 3\ \text{fixed}).
\]
In particular, if every algebra of length $r$ over every algebraically closed field is smoothable, the same conclusion holds without a hypothesis on the fibers.
\end{theorem}

\begin{proof}
We verify the three conditions of \cref{src:3.9} for $U_r\subset P_r$.
The tool is an open subset of the law scheme on which everything is explicit: the laws for which the powers of $e_1$ form a basis.
Such a law is the multiplication of $B[t]/(f(t))$ for a monic polynomial $f$ of degree $r$, written in another basis, and this description is valid over every ring $B$.
On this open subset the scheme $X_r$ is all of $\mathcal H_r$ and its ring is a localization of a polynomial ring over $\Z$.
The irreducibility hypothesis makes the open subset dense in each special fiber.

\smallskip\noindent
Step 1: the chart of laws generated by one element.
Let $\Delta\in H_r$ be the determinant of the columns $1,e_1,e_1^{2},\dots,e_1^{r-1}$ in the fixed basis, computed with the universal law.
Consider a law over an arbitrary coefficient ring $B$ in which $\Delta$ is invertible.
Then the powers $1,e_1,\dots,e_1^{r-1}$ form a basis, and the relation that expresses $e_1^{r}$ in this basis,
\[
e_1^{r}=a_{r-1}e_1^{r-1}+\dots+a_1e_1+a_0 ,
\]
fixes its coefficients uniquely.
With $f(t)=t^{r}-a_{r-1}t^{r-1}-\dots-a_0$, the multiplication is the transport of the multiplication on the monic quotient $B[t]/(f(t))$ by the matrix $N$ whose columns are the powers of $e_1$.
The first two columns of $N$ are the prescribed coordinate vectors of $e_0$ and $e_1$.
Conversely, choose the $r$ coefficients of a monic relation and an invertible matrix $N$ whose first two columns are the prescribed $e_0,e_1$ and whose other columns are arbitrary; these columns give the successive powers of $e_1$.
Transport the law of the monic quotient $B[t]/(f(t))$ by this matrix.
The two constructions are inverse to each other over every ring.
So the chart ring is a localization of a polynomial ring over $\Z$,
\[
H_r[1/\Delta]\cong\Z\bigl[a_0,\dots,a_{r-1},\ N_{il}\ (2\le l\le r-1)\bigr]\bigl[\det(N)^{-1}\bigr],
\]
in $r+r(r-2)=d_r$ variables.
This is a statement about the ring itself, and it says more than a parameterization of the geometric points of the chart would.

\smallskip\noindent
Step 2: on the chart, $U_r$ equals $H_r$.
Over a field of characteristic zero the monic polynomials with distinct roots form a dense open subset of the chart, and their laws become split over an algebraic closure.
An element of the chart ring that maps to zero in $P_r[1/\Delta]$ vanishes at every split law, so it vanishes on a dense subset of the chart in characteristic zero.
Therefore the map from the chart ring to $P_r[1/\Delta]$ has zero kernel after tensoring with $\Q$, and it has zero kernel integrally because the chart ring has no torsion.
Thus
\[
U_r[1/\Delta]=H_r[1/\Delta],
\]
and this ring is normal.

\smallskip\noindent
Step 3: the special fibers.
Fix a prime number $p$.
The chart is nonempty in the orbit of split laws over each algebraically closed field: assign $r$ distinct coordinate values to $e_1$ and complete the vectors $1,e_1$ to a basis; the powers of $e_1$ are then the columns of an invertible Vandermonde matrix.
So the chart is a nonempty open subset of the special fiber of $X_r$ at $p$.
This fiber is irreducible by hypothesis, so the chart contains its generic point and is dense in it.
By Step 2 the chart of the special fiber is the spectrum of $H_r[1/\Delta]/p$, a localization of a polynomial ring over $\F_p$.
It is geometrically integral, and the laws of monic polynomials with distinct roots, which are split over $\overline{\F_p}$, are dense in it.

We pass to the geometric special fiber.
The complement of the dense chart in the special fiber has strictly smaller dimension.
Extension of the base field to an algebraic closure preserves the dimensions of components.
So every component of the geometric special fiber has the dimension of the special fiber, and none is contained in the complement of the chart: every geometric component meets the chart.
The chart is irreducible over $\overline{\F_p}$.
Hence the geometric special fiber is irreducible, and the split orbit is dense in it.
Its underlying space is therefore $S_r(\overline{\F_p})$, which is the first assertion of the theorem.
The parameter fiber $\Spec(P_r/pP_r)$ dominates the special fiber as well, because over $\overline{\F_p}$ its image is the set of split laws, which is dense.

\smallskip\noindent
Step 4: bounded saturation.
We check the hypotheses of \cref{src:3.9} for $U=U_r$ and $P=P_r$.
Both are domains of finite type that contain $\Z$, and $P_r$ is normal.
Let $p$ be a prime number.
Condition (i) holds because $P_r/pP_r$ is a domain and because the parameter fiber dominates the special fiber by Step 3.
Condition (ii) is the hypothesis of the theorem.
Condition (iii) holds because the generic point of the special fiber lies in the chart $\Spec U_r[1/\Delta]$, which is normal by Step 2.
So all three hypotheses are verified, including normality at the generic point of the special fiber, and \cref{src:3.9} gives \eqref{eq:src:4.3}.

\smallskip\noindent
Step 5: the universal law over $U_r$.
Over $P_r$ the universal multiplication tensor has rank $r$, because the law is split there.
A geometric prime fiber of the universal law over $U_r$ is a geometric point of $X_r$.
In characteristic zero it lies in the split closure, and in characteristic $p$ it lies in the split closure by Step 3.
So all geometric prime fibers of the universal law are smoothable, and by \cref{src:4.1:lem2} their multiplication tensors have asymptotic rank $r$.
The last assertion of \cref{src:3.9}, which combines bounded saturation, the formula in finite characteristic and the removal of the denominator, gives asymptotic rank at most $r$ for the universal multiplication tensor over $U_r$.

\smallskip\noindent
Step 6: an arbitrary algebra.
Let $C$ be an algebra over $A$ as in the theorem.
Localize at a maximal ideal $\mathfrak m$ of $A$.
The unit can be put first in a basis of $C_{\mathfrak m}$ over the local ring $A_{\mathfrak m}$: in any basis some coordinate of the unit is invertible, because the unit is nonzero in the nonzero residue algebra, and the corresponding basis element can be exchanged for the unit.
So $C_{\mathfrak m}$ is given by a law $\lambda\colon H_r\to A_{\mathfrak m}$.
Let $g$ be an element of the kernel of $H_r\to U_r$.
It vanishes at every split law over every algebraically closed field, hence on the closure of the split laws, hence at every geometric prime fiber of $C_{\mathfrak m}$, by smoothability.
So $\lambda(g)$ lies in every prime ideal of $A_{\mathfrak m}$ and is nilpotent.
Therefore $\lambda$ induces a ring map from $U_r$ to the reduced quotient of $A_{\mathfrak m}$.
Over this quotient the law of $C$ is a specialization of the universal law over $U_r$, given by a ring map and not only at the level of points.
By Step 5 the multiplication tensor of $C$ has asymptotic rank at most $r$ over the reduced quotient of $A_{\mathfrak m}$.
Nil invariance (\cref{src:3.2}) gives the same bound over $A_{\mathfrak m}$, and the formula of \cref{src:3.1} gives it over $A$.
Combined with \eqref{eq:src:4.1} this is the equality of the theorem.

\smallskip\noindent
Step 7: the two remaining cases.
Suppose that every algebra of length $r$ over every algebraically closed field is smoothable.
Then all geometric points of $X_r$ already lie in the field split closure.
The geometric special fibers are then irreducible, and so are the special fibers, which are their images.
This is the irreducibility hypothesis of the theorem, and the hypothesis on the fibers of $C$ holds for every $C$.

The case $r=1$ requires no chart.
Locally the unit generates the free module of rank one, so $C=A$ and the multiplication is the multiplication of scalars, of rank one.
\end{proof}

\subsection{A dimension criterion}
\label{sec:src:4.2}

The hypothesis of \cref{src:4.1} is that the special fiber of $X_r$ at every prime is irreducible.
The geometric special fiber contains the split closure, which is irreducible of dimension $d_r$, and we show below that each of its components has this same dimension.
So the hypothesis can fail only through a second component of dimension $d_r$, and a general law on such a component is not smoothable.
The theorem excludes such components when the nonsmoothable laws form a set of dimension smaller than $d_r$.
Its last part says that, once the special fibers of $X_r$ are known to be split closures, smoothability passes from the generic fiber of an algebra over a domain of characteristic zero to all its fibers.

\begin{theorem}\label{src:4.2}
The following hold for the scheme $X_r$ of split laws.
\begin{enumerate}[label=(\roman*)]
\item If in every rational characteristic the nonsmoothable geometric laws of length $r$ have dimension less than $d_r$, the hypotheses of \cref{src:4.1} hold.
\item More generally it suffices to bound by $<d_r$ the dimension of the nonsmoothable laws in the geometric special fiber of $X_r$.
\item Whenever the geometric special fibers of $X_r$ equal the field split closures, a finite free algebra of length $r$ over a domain of characteristic zero with smoothable geometric generic fiber has smoothable geometric fibers at every prime.
\end{enumerate}
\end{theorem}

In (i) the nonsmoothable geometric laws in characteristic $p$ are the laws over $\overline{\F_p}$ outside the split closure $S_r(\overline{\F_p})$; they form an open subset of $\mathcal H_r(\overline{\F_p})$.

\begin{proof}
The generic fiber of $U_r$ has dimension $d_r$; that is, the fraction field of $U_r$ has transcendence degree $d_r$ over $\Q$.
Let $p$ be a prime number.
Each minimal prime over $pU_r$ has height one, by the principal ideal theorem in the domain $U_r$ of characteristic zero.
The dimension formula in \cref{src:3.6} then shows that its residue field has transcendence degree $d_r$ over $\F_p$.
So each component of the special fiber has dimension $d_r$ over $\F_p$.
Its geometric components after extension to the algebraic closure all have the same dimension $d_r$.

The field split closure $S_r(\overline{\F_p})$ is a closed subset of the geometric special fiber.
Suppose that the geometric special fiber had an irreducible component not contained in it.
The part of this component outside the split closure would be a nonempty open subset of the component, of dimension $d_r$, and it would consist of nonsmoothable laws.
This contradicts the strict bound on the dimension in (ii), and the bound in (i) implies the one in (ii).
Hence the geometric special fiber is the split closure as a set, it is irreducible, and so is the special fiber $\Spec(U_r/pU_r)$.
This proves (i) and (ii).
The argument concerns underlying spaces only, and it does not require the special fiber to be reduced as a scheme.

For the specialization assertion (iii), let $A$ be a domain of characteristic zero and $C$ a finite free algebra of rank $r$ over $A$ whose geometric generic fiber is smoothable.
Cover $\Spec A$ by principal open sets on which $C$ has a basis whose first element is the unit; this is possible by the argument of Step 6 of the proof of \cref{src:4.1}.
On such a set, with ring $A[1/s]$, the algebra is given by a law $\lambda\colon H_r\to A[1/s]$.
Let $g$ be one of the integral equations of the split closure, an element of the kernel of $H_r\to U_r$.
It vanishes at the generic point of $\Spec A$, which has characteristic zero, by smoothability of the geometric generic fiber.
Since the coordinate ring $A[1/s]$ of the chart is a domain, $\lambda(g)$ vanishes identically on the chart.
So $\lambda$ factors through $U_r$, and all geometric fibers of $C$ lie in $X_r$.
In characteristic zero they lie in the generic fiber of $X_r$, and in characteristic $p$ in the geometric special fiber; in both cases this is the field split closure.
Hence they are smoothable.
\end{proof}

The strict inequality of dimensions in this theorem is a geometric way to make sure that the condition of bounded saturation on the generic point of the special fiber holds: the generic point must lie in a normal open set, and here it lies in the chart of the proof of \cref{src:4.1}.

\subsection{Ranks up to ten}
\label{sec:src:4.3}

The criterion reduces the multiplication problem for algebras of a given small rank $r$ to a problem about the components of the integral scheme $X_r$.
For $r\le 7$ every algebra over an algebraically closed field is smoothable, and the criterion applies with no condition.
For $r=8,9,10$ there are algebras that are not smoothable, and the hypothesis of the criterion is verified through the dimension estimates of \cref{src:4.2}.
At $r=10$ one family of local algebras has the critical dimension $d_{10}=90$, and it is excluded by a computation of a tangent space over the integers.
The next theorem is the principal application of the criterion.
Its dimension and tangent calculations are given in \cref{sec:src:A,sec:src:B}.

\begin{headline}
\begin{theorem}\label{src:4.3}
Let $A$ be any nonzero commutative unital ring, and let $C$ be a finite free commutative associative unital algebra of rank $r$ over $A$, with $1\le r\le 10$.
If every geometric prime fiber of $C$ is smoothable, then for each fixed $m\ge 3$,
\begin{equation}\label{eq:src:4.4}
\tR_A\bigl(M_C^{(m)}\bigr)=r.
\end{equation}
If the base is a domain of characteristic zero, smoothability of the geometric generic fiber already implies smoothability of all the geometric prime fibers for these lengths.
The premise on the fibers is automatic for $r\le 7$.
\end{theorem}
\end{headline}

\begin{proof}
\Cref{sec:src:A} proves that every algebra of length at most seven over an algebraically closed field is smoothable, in every characteristic; this is \cref{src:A.2}.
For these lengths the last assertion of \cref{src:4.1} gives \eqref{eq:src:4.4} with no premise on the fibers.

\Cref{sec:src:B} establishes the requisite coincidence of the geometric special fibers of $X_r$ with the field split closures through length nine.
For lengths eight and nine it shows, in \cref{src:B.2} and in the estimate for products of local laws that follows it, that every class of nonsmoothable laws has dimension smaller than $d_r$, and then \cref{src:4.2} applies.

Let $r=10$.
Each component of the geometric special fiber of $X_{10}$ has dimension $d_{10}=90$, by the dimension formula as in the proof of \cref{src:4.2}.
A component not contained in the field split closure would have an open subset of dimension $90$ that consists of nonsmoothable laws.
We go through the nonsmoothable laws.
If a nonlocal law is nonsmoothable, at least one of its local factors is nonsmoothable, and the length of this factor can only be eight or nine.
The dimension estimate for products of blocks in \cref{sec:src:B} and \cref{src:B.2} give dimension less than $90$ for the class of such laws.
The local laws are sorted by their Hilbert function, the sequence of the dimensions of the successive quotients of the powers of the maximal ideal.
All classes of local laws other than the class with Hilbert function $(1,6,3)$ have dimension less than $90$ by \cref{src:B.3}.
The class $(1,6,3)$ meets the special fiber of $X_{10}$ in dimension less than $90$ by \cref{src:B.4}.
There are finitely many partitions of ten into lengths of local factors and finitely many Hilbert functions, and all these classes are constructible.
Thus their union cannot contain the open subset of dimension $90$ of that component.
By \cref{src:4.2}, the geometric special fibers of $X_{10}$ coincide with the field split closures.

For $r=8,9,10$, \cref{src:4.1} now gives bounded saturation and the upper bound over every base, and with the lower bound \eqref{eq:src:4.1} this is the equality \eqref{eq:src:4.4}.
The assertion that smoothability passes from the generic fiber to all prime fibers is the specialization conclusion of \cref{src:4.2}; for lengths through seven it holds by \cref{src:A.2}.
\end{proof}

\begin{remark}\label{src:4.3:rem1}
\Cref{src:4.3} concerns the asymptotic rank of the multiplication tensor over a ring.
It is not a statement about a border rank over the ring, about the rank at exponent one, that is, the rank of the multiplication tensor itself, or about the smoothability of every algebra of length eight, nine or ten.
The last claim would be false: \cref{src:B.4} exhibits an algebra of length eight that is nonsmoothable in all characteristics.
The proof avoids a classification theorem for algebras in small characteristic.
In its place \cref{sec:src:B} uses exact counts of the tail coefficients of presentations, explicit identities between coefficients, and integer minors of the linearized equations of the integral law scheme.
\end{remark}

\subsection{Fibers generated by two elements}
\label{sec:src:4.4}

There is a second route to the asymptotic multiplication rank over a ring, independent of \cref{src:4.1}, for algebras whose geometric fibers are generated by two elements.
It gives the value $r$ for every rank $r$.
An algebra generated by two elements is a quotient of a polynomial ring in two variables, so it is a point of the Hilbert scheme of points of the affine plane.
The route uses the theorem on the relative Hilbert scheme of a surface, \cref{src:A.1}: over $\Z$ this scheme is smooth, and over every algebraically closed field it is irreducible with a dense set of configurations of distinct points.
This replaces any attempt to classify the algebras of a fixed length.
Because the fibers of this scheme are reduced and the configurations of distinct points are dense in them, the ring of the universal algebra embeds purely into a ring over which the algebra is split.
The bound then comes from \cref{src:2.5}, with no denominators to remove.

\begin{theorem}\label{src:4.4}
Let $C$ be a finite free unital commutative associative algebra of rank $r$ over a nonzero commutative ring $A$.
Suppose that at every geometric maximal residue field its fiber can be generated as an algebra by at most two elements.
Then $\tR_A(M_C^{(m)})=r$ for every fixed $m\ge 3$, with no bound on $r$.
\end{theorem}

\begin{proof}
For a list $\mathcal B$ of $r$ monomials in two variables, consider the universal algebra generated by two elements in which these monomials form a basis.
Its ring of parameters $H_{\mathcal B}$ embeds, purely as an abelian group, in a ring over which the algebra is split, and this gives the bound $r$ over $H_{\mathcal B}$.
An algebra as in the theorem is covered, after a faithfully flat extension of $A$, by pieces on which two general elements generate it with some $\mathcal B$ as a basis.

\smallskip\noindent
Step 1: the chart of a monomial basis.
Fix an ordered list $\mathcal B$ of $r$ distinct monomials in $X,Y$, including the monomial one.
The universal chart $H_{\mathcal B}$ of the monomial basis $\mathcal B$ has as variables the entries of two commuting $r\times r$ multiplication matrices, which we again call $X$ and $Y$.
We impose the equations that $X$ and $Y$ commute, and that the listed monomials in $X,Y$, applied to the coordinate vector $e_0$ of the unit, give the corresponding basis vectors.
These equations represent the finite quotients of the polynomial ring in two variables that are free with the basis $\mathcal B$.
Indeed, for matrices over a ring $B$ that satisfy them, the map $f\mapsto f(X,Y)e_0$ from $B[X,Y]$ to $B^{r}$ is surjective, and its kernel is an ideal because $f(X,Y)$ commutes with $X$ and $Y$.
Conversely, multiplication by the two variables in such a quotient recovers the matrices.
So the chart is the corresponding open subset of the relative Hilbert scheme of $r$ points of the affine plane.
By \cref{src:A.1} it is flat over $\Z$, and its geometric fibers are reduced and irreducible; the chart is nonempty, as the next step shows.

\smallskip\noindent
Step 2: the split parameter ring.
Evaluate the monomial list on $r$ independent pairs of indeterminates $(a_i,b_i)$, and let $\delta$ be the determinant of the $r\times r$ evaluation matrix.
The expansion of this determinant has distinct monomials for distinct permutations, because the variables of different rows are independent and the monomials of the list are distinct.
So all nonzero coefficients of $\delta$ are $\pm1$, and $\delta$ is nonzero modulo every prime.
Put
\[
P_{\mathcal B}=\Z[a_i,b_i,1/\delta].
\]
Over $P_{\mathcal B}$ the evaluation at the $r$ points $(a_i,b_i)$ maps the polynomial ring in two variables onto the split algebra $P_{\mathcal B}^{\,r}$, and the monomials of $\mathcal B$ map to a basis because $\delta$ is invertible.
This is a point of the chart with values in $P_{\mathcal B}$, the split evaluation map
\[
H_{\mathcal B}\longrightarrow P_{\mathcal B}.
\]

\smallskip\noindent
Step 3: purity.
After extension to an algebraically closed field, the image of the split configurations is dense in the chart: it consists of the configurations of distinct points for which the evaluations of $\mathcal B$ form a basis, and the distinct points are dense by \cref{src:A.1}.
The chart is reduced, so a function that vanishes on a dense set is zero.
Hence the ring homomorphism $H_{\mathcal B}\to P_{\mathcal B}$ is injective after extension to $\Q$ or to any $\F_p$.
Flatness of $H_{\mathcal B}$ over $\Z$ gives the injection over $\Z$.
The injection modulo every prime $p$ implies purity as an inclusion of abelian groups, by the Smith form and induction on prime powers.
More explicitly, if $f\in H_{\mathcal B}$ is divisible by $p$ in $P_{\mathcal B}$, then it is zero in $P_{\mathcal B}/p$, hence zero in $H_{\mathcal B}/p$, so it is divisible by $p$ in $H_{\mathcal B}$.
One can cancel $p$ and repeat the argument, because the rings have no torsion.
Thus an element of $H_{\mathcal B}$ that is divisible by an integer in $P_{\mathcal B}$ is divisible by it in $H_{\mathcal B}$, and finite integer linear systems descend as in Step 1 of the proof of \cref{src:3.10}.

The universal multiplication tensor over $H_{\mathcal B}$ has rank $r$ in $P_{\mathcal B}$, where the algebra is split.
By \cref{src:2.5} it has asymptotic rank at most $r$ over $H_{\mathcal B}$.

\smallskip\noindent
Step 4: two general elements of $C$.
Choose a basis $c_1,\dots,c_r$ of $C$ and let $\xi=\sum_i\sigma_ic_i$ and $\eta=\sum_i\tau_ic_i$ be two generic linear combinations, with coefficients that are indeterminates of a polynomial extension of $A$.
Over a field, if a pair of elements generates an algebra of dimension $r$, then the monomials of degree at most $r-1$ in the pair already span it.
Indeed, the spaces spanned by the monomials of degree at most $d$ increase with $d$, the first has dimension one, and as soon as one step fails to increase the dimension the sequence is stationary for good.
List the finitely many determinants $\Delta_{\mathcal B}$, one for each possible list $\mathcal B$ of $r$ distinct monomials of degree at most $r-1$ that includes one: $\Delta_{\mathcal B}$ is the determinant of the coordinates of the monomials of $\mathcal B$ in $\xi,\eta$ with respect to the basis $c_1,\dots,c_r$.
It is a polynomial in the $\sigma_i,\tau_i$ with coefficients in $A$.
On each maximal residue field of $A$ at least one $\Delta_{\mathcal B}$ is a nonzero polynomial, by the assumed generation of the geometric fiber: two generators of the geometric fiber are a point at which some $\Delta_{\mathcal B}$ does not vanish.

\smallskip\noindent
Step 5: a faithfully flat cover.
With additional independent indeterminates $\lambda_{\mathcal B}$ let
\[
f=\sum_{\mathcal B}\lambda_{\mathcal B}\Delta_{\mathcal B}.
\]
Let $A'$ be the localization at $f$ of the polynomial extension of $A$ in all the indeterminates $\sigma_i,\tau_i,\lambda_{\mathcal B}$.
It is flat over $A$.
It is faithfully flat, since all its fibers over the maximal ideals of $A$ are nonzero: modulo a maximal ideal $f$ is a nonzero polynomial over a field by Step 4.
In $A'$ the element $f$ is a unit, so the determinants $\Delta_{\mathcal B}$ generate the unit ideal.
On the principal chart of this cover where a given $\Delta_{\mathcal B}$ is invertible, the monomials of $\mathcal B$ in $\xi,\eta$ are a basis of $C$.
There the algebra is a quotient of the polynomial ring in two variables that is free with basis $\mathcal B$, so its law specializes from $H_{\mathcal B}$ by a ring map, and not only at geometric points.
By Step 3 the multiplication tensor of $C$ has asymptotic rank at most $r$ over each of these charts.

\smallskip\noindent
Step 6: descent to $A$.
Every local ring of $A'$ at a maximal ideal is a localization of one of the charts, so the formula of \cref{src:3.1} gives asymptotic rank at most $r$ over $A'$.
A faithfully flat extension is pure, and pure descent (\cref{src:2.4}) gives the bound over $A$ itself.
The lower bound is \eqref{eq:src:4.1}.
\end{proof}

\begin{remark}\label{src:4.4:rem1}
In particular the theorem applies if each local factor of each geometric maximal fiber has embedding dimension at most two.
A local algebra of embedding dimension at most two is generated by two elements, lifts of generators of its maximal ideal modulo the square of the maximal ideal (see \cref{sec:src:A}).
And over an algebraically closed field a finite product of local algebras, each generated by two elements, is generated by two elements.
To see this, take the two generators of each factor in its maximal ideal and shift the first generator by a constant, with distinct constants on the different factors.
The element $x$ of the product formed by the shifted first generators has a different generalized eigenvalue on each factor, so by the Chinese remainder theorem for polynomials in one variable the idempotents of the factors are polynomials in $x$.
With the idempotents, the first generators are recovered from $x$, and the second generators from the element $y$ formed by the second generators.
So $x$ and $y$ generate the product.
\end{remark}

\subsection{Monomial quotients}
\label{sec:src:4.5}

The last family is treated directly, without the scheme $X_r$ and without the appendices.
A subset $D$ of $\N^{s}$ is a downset for the coordinatewise order if with every $\alpha$ it contains every $\beta$ with $\beta\le\alpha$ in each coordinate.
For a finite downset the monomials $x^{\alpha}$ with $\alpha\notin D$ span an ideal of the polynomial ring in $s$ variables, and the quotient is a free module with the monomials $x^{\alpha}$, $\alpha\in D$, as a basis.
For these algebras we write down a deformation to the split algebra over the integers.
Each monomial is replaced by a product of linear factors whose roots lie on a grid, and the deformed algebra is the algebra of functions on $r$ points of the grid.
This gives the asymptotic rank $r$ over every ring.
With the extraction of \cref{src:3.4} it also gives, for every power of the multiplication tensor, an explicit identity over the integers.
In the statement $C$ denotes a constant, and the algebra is written $C_A$.

\begin{theorem}\label{src:4.5}
Let $D\subset\N^{s}$ be a finite nonempty coordinatewise downset, with $r=\abs{D}$.
For the free monomial quotient
\[
C_A=A[x_1,\dots,x_s]/(x^{\alpha}:\alpha\notin D)
\]
over any nonzero commutative unital ring $A$, the asymptotic rank of the multiplication tensor of every fixed arity is $r$.
Moreover, for fixed $D$ and order $m$, there are explicit integer identities for its $N$-th powers with rank at most $r^{N}(CN+1)^{2(m-1)}$ for a fixed constant $C$.
\end{theorem}

\begin{proof}
We deform the monomial quotient over the polynomial ring in the grid positions.
The deformed algebra is the monomial quotient when all positions are zero, and it is split once the differences of the positions on each axis are inverted.
The ring of positions is pure in this localization, so \cref{src:2.5} gives the bound $r$, and setting the positions to zero gives it for the monomial quotient.
For the explicit identities we put the positions on a family with two parameters and extract coefficients in each of them.

\smallskip\noindent
Step 1: the grid algebra.
Introduce independent grid positions $t_{j,l}$ with $1\le j\le s$ and $0\le l\le\max_{\alpha\in D}\alpha_j$, and put
\[
P_\alpha(x)=\prod_{j=1}^{s}\ \prod_{0\le l<\alpha_j}(x_j-t_{j,l})\qquad(\alpha\in\N^{s}).
\]
We extend the sequence of positions by zero outside the index range where this is needed.
The polynomials $P_\alpha$ have coefficients in the ring $\Z[t]$ of polynomials in the grid positions.
Each $P_\alpha$ is $x^{\alpha}$ plus terms with smaller exponents, so the $P_\alpha$ form a triangular basis of the polynomial ring in $x_1,\dots,x_s$ as a module over $\Z[t]$.
Writing $x_j=(x_j-t_{j,\alpha_j})+t_{j,\alpha_j}$ gives
\[
x_j\,P_\alpha=P_{\alpha+e_j}+t_{j,\alpha_j}\,P_\alpha ,
\]
where $e_j$ is the $j$-th unit vector.
If $\alpha\notin D$ then $\alpha+e_j\notin D$, because $D$ is a downset.
The span of the outside basis elements $P_\alpha$, $\alpha\notin D$, is therefore an ideal.
It is generated by the finitely many $P_\beta$ with $\beta$ minimal outside $D$, since every $P_\alpha$ with $\alpha\notin D$ is a multiple of one of them.
Its quotient is finite free over $\Z[t]$ with basis $P_\alpha$ for $\alpha\in D$.
We call it the grid algebra.
Its multiplication constants in this basis are polynomials in the grid positions over $\Z$.
At all positions zero we have $P_\alpha=x^{\alpha}$, and the grid algebra is the original monomial quotient.

\smallskip\noindent
Step 2: the grid algebra is split after inverting differences.
Invert all differences $t_{j,l}-t_{j,l'}$ of two distinct grid positions on the same axis $j$.
For $\alpha\in D$ let $t_\alpha=(t_{j,\alpha_j})_j$; these are $r$ points of the grid.
Evaluation at the points $t_\alpha$ annihilates the outside ideal.
Indeed, for an outside index $\beta$ and $\alpha\in D$ some coordinate has $\beta_j>\alpha_j$, since otherwise $\beta$ would lie in the downset, and then $P_\beta$ contains the factor $x_j-t_{j,\alpha_j}$.
So evaluation is a homomorphism of algebras from the grid algebra to the split algebra of rank $r$.
Its matrix on the free basis has the entries
\[
P_\gamma(t_\alpha)=\prod_{j=1}^{s}\ \prod_{0\le l<\gamma_j}(t_{j,\alpha_j}-t_{j,l})\qquad(\alpha,\gamma\in D),
\]
which vanish unless $\gamma\le\alpha$ in every coordinate.
The matrix is triangular in an order that extends the coordinatewise order, and its diagonal entries are products of differences, all units.
Hence evaluation is an isomorphism onto the split algebra.

\smallskip\noindent
Step 3: the asymptotic rank.
The product of the differences is nonzero modulo every rational prime.
So the reduction modulo $p$ of the ring $\Z[t]$ injects into the reduction of its localization, for every prime $p$.
By the argument with prime powers of Step 3 of the proof of \cref{src:4.4}, the localization is a pure extension of $\Z[t]$ as an inclusion of abelian groups.
Over the localization the multiplication tensor of the grid algebra has rank $r$ by Step 2.
Pure descent (\cref{src:2.5}) gives asymptotic rank at most $r$ over $\Z[t]$.
The ring map from $\Z[t]$ to $A$ that sends all positions to zero specializes the grid algebra to $C_A$, so the multiplication tensor of $C_A$ has asymptotic rank at most $r$.
The lower bound is \eqref{eq:src:4.1}.
This proves the assertion on the asymptotic rank.

\smallskip\noindent
Step 4: the explicit identities.
Choose a single interpolation parameter $u$ and a deformation parameter $z$, and take the grid positions
\[
t_{j,l}=z\,u^{l}.
\]
In the ring $\Z[u]_{\mathrm{prim}}[z,z^{-1}]$ all the differences on an axis are units: they are $z(u^{l}-u^{l'})$, and their factors $u^{l}-u^{l'}$ are nonzero polynomials in $u$ with coefficients $\pm 1$, hence primitive.
Let $T(z)$ be the multiplication tensor of order $m$ of the grid algebra at these positions, in the basis $P_\alpha$.
Its entries are polynomials in $z$ and $u$ with integer coefficients, and $T(0)$ is the multiplication tensor of the monomial quotient over $\Z$.
By Step 2 the tensor $T(z)$ is a sum of $r$ pure tensors over $\Z[u]_{\mathrm{prim}}[z,z^{-1}]$, one for each point $t_\alpha$; this is the decomposition of the split algebra transported by the evaluation isomorphism.
Choose a common primitive polynomial $Q(u)$ and a nonnegative integer $a$ that clear all the denominators in $u$ and all the negative powers of $z$ in this decomposition.
This gives an identity over integer polynomials,
\[
Q(u)\,z^{a}\,T(z)=\sum_{i=1}^{r}\ \bigotimes_{j=1}^{m}F_{ij}(z,u),
\]
with vectors $F_{ij}$ whose entries lie in $\Z[z,u]$.
The degrees in both parameters depend only on the fixed $D$ and $m$; let $C$ bound them.

Take the $N$-th tensor power of this identity and then the coefficient of $z^{aN}$.
The left side gives $Q(u)^{N}\,T(0)^{\otimes N}$.
On the right side there are $r^{N}$ words.
For each word we expand the first $m-1$ legs into powers of $z$ and take in the last leg the coefficient of the one power of $z$ that brings the total exponent to $aN$.
This costs a factor $(CN+1)^{m-1}=O(N^{m-1})$ for each word.
Then we apply in the variable $u$ the coefficient functional of the proof of \cref{src:3.4}, built from weights $w_e$ with $\sum_e w_eq_e=1$ for the coefficients $q_e$ of the primitive polynomial $Q(u)^{N}$.
It removes $Q(u)^{N}$ from the left side, and on the right side it costs another factor $(CN+1)^{m-1}=O(N^{m-1})$.
The result is an identity over $\Z$ that expresses $T(0)^{\otimes N}$ as a sum of at most $r^{N}(CN+1)^{2(m-1)}$ pure tensors.
These are the asserted identities.
They have integer entries, so they remain valid after substitution in every ring $A$.
\end{proof}

\begin{remark}\label{src:4.5:rem1}
For example, the downset that consists of zero and the $s$ unit vectors gives the algebra $A[x_1,\dots,x_s]/(x_ix_j:1\le i\le j\le s)$, in which the ideal generated by the variables has square zero.
So the theorem includes algebras of this form, with a radical of square zero, of arbitrarily large rank.
Over a field, the geometric statement that quotients by monomial ideals are smoothable is classical; see \cite[Proposition 4.18]{CEVV09} for a proof in all characteristics.
What the theorem adds is arithmetic: identities over one common ring for the ranks of all powers.
The estimate concerns a fixed downset.
It does not assert a uniform bound on the cost of computing the identities, and it does not assert that the multiplication tensor of an arbitrary monomial quotient has a decomposition of rank $r$.
\end{remark}

\section{Multiplication at arbitrary length}\label{loc:S07:sec}

In \cref{sec:src:4} we asked when the multiplication tensor $M_C^{(m)}$ of a finite free commutative algebra $C$ of rank $r$ over a ring $A$ has asymptotic rank $r$, the smallest value that the lower bound \eqref{eq:src:4.1} allows.
The general answer given there, \cref{src:4.3}, covers every algebra whose geometric fibers are smoothable, but only for $r\le 10$.
Two further results of that section allow any rank and apply to special fibers: \cref{src:4.4} to fibers generated by two elements, and \cref{src:4.5} to quotients by monomial ideals.

This section adds four families of algebras of arbitrary rank.
The bound on $r$ is replaced by a condition on the structure of the fibers of $C$.
Firstly, every geometric fiber over a maximal ideal is a complete intersection (\cref{src:14.8:thm1}).
Secondly, every such fiber is smoothable and is a nonsingular point of the scheme of algebra laws (\cref{src:14.8:thm2}).
Thirdly, every geometric fiber is a local algebra in which the cube of the radical $\mathfrak m$ is zero and the square of the radical has dimension at most two (\cref{src:14.9:thm2}).
Fourthly, every geometric fiber is a local algebra that is either of the third kind or has $\mathfrak m^4=0$ and $\dim\mathfrak m^3=1$, with $\dim\mathfrak m^2/\mathfrak m^3\le 4$ and a rank condition on the multiplication pairing between $\mathfrak m/\mathfrak m^2$ and $\mathfrak m^2/\mathfrak m^3$ (\cref{src:14.10:thm1}).
In each case we prove that $\tR_A(M_C^{(m)})=r$ for every fixed order $m\ge 3$.

The classes are of interest for what they contain.
A quotient $A[x_1,\dots,x_k]/(f_1,\dots,f_k)$ that is finite free over $A$ has complete intersection fibers.
Examples are $A[x]/(f)$ for a monic polynomial $f$ and the group algebra of a finite abelian group.
So the first class contains the algebras behind polynomial multiplication and behind cyclic convolution in any number of variables, and the theorem applies to them over rings in which the roots of unity and the inverses used by the usual fast algorithms are missing.
The third and the fourth class consist of local algebras that may need any number of generators.
Among the algebras of rank above ten, these are not reached by the results of \cref{sec:src:4}.

The obstacle is the one described at the start of \cref{sec:src:4}.
Over a field, a smoothable algebra has asymptotic rank $r$ because it is a limit of split algebras.
Over a ring, limits taken separately in each characteristic do not combine into one decomposition.
The four proofs below get past this in the same way.
We place the law of $C$, locally on the base, in a family of laws over a ring $U$ that is torsion-free as an abelian group.
We find a larger ring $P\supseteq U$ over which the asymptotic rank of the family is at most $r$: over $P$ the family is split, or it can be deformed in one parameter into a product of algebras whose rates are known.
We show that $U\subset P$ is pure as an inclusion of abelian groups.
Then \cref{src:2.5} returns the bound from $P$ to $U$, and the bound for $C$ follows by specialization.

For the first two families $U$ is the coordinate ring of an open piece of the law scheme, and the work is to show that this piece is smooth over $\Z$ with the split laws dense in each of its fibers.
For the last two families we reduce to valuation rings by the local-to-global formula of \cref{sec:src:14.1}, bring the law to a normal form with polynomial parameters, and take for $U$ the polynomial ring on these parameters.

We keep the notation of \cref{sec:src:4.1}.
Throughout, $A$ is a nonzero commutative ring, $C$ is a finite free commutative associative unital $A$-algebra of rank $r\ge 1$, and $M_C^{(m)}$ is the tensor of the multiplication map $C^{\otimes_A(m-1)}\to C$.
We call the asymptotic rank $\tR_A(T)$ of a tensor $T$ its rate over $A$.
The geometric fiber of $C$ at a prime ideal $\mathfrak p$ of $A$ is the base change of $C$ to an algebraic closure of the residue field $\kappa(\mathfrak p)$.
We speak of geometric maximal fibers when $\mathfrak p$ runs over the maximal ideals, and of geometric prime fibers when it runs over all primes; the first two theorems need a hypothesis at the maximal ideals only, and the last two need it at every prime.

For $r\ge 2$, $H_r$ is the ring of laws on an ordered basis $e_0=1,e_1,\dots,e_{r-1}$ and $\mathcal H_r=\Spec H_r$ is the law scheme, so that the structure constants of an algebra in a basis that begins with the unit are a point of $\mathcal H_r$.
The ring $P_r$ parametrizes split laws: over it the universal law is coordinatewise multiplication, transported by an invertible matrix.
The scheme $X_r=\Spec U_r\subset\mathcal H_r$, where $U_r$ is the image of $H_r\to P_r$, is the closure of the split laws over $\Z$, and $d_r=r(r-1)$ as in \eqref{eq:src:4.2}.
Over an algebraically closed field $K$, a law is split if its algebra is isomorphic to $K^r$, and smoothable if it lies in the closure $S_r(K)$ of the split laws, which is irreducible of dimension $d_r$.

The last step of each proof uses the same criterion for purity, so we isolate it.
An inclusion of rings $U\subset P$ is pure as an inclusion of abelian groups if every finite system of linear equations with integer coefficients and right-hand side in $U$ that has a solution in $P$ also has a solution in $U$.
By \cref{src:2.5} the asymptotic rank of a tensor over $U$ does not change under such an extension.
The criterion below was already used inside the proof of \cref{src:4.4}.

\begin{lemma}\label{src:14.8:lem1}
Let $U\subset P$ be commutative rings such that $P$ is torsion-free as an abelian group.
Suppose that the map $U/pU\to P/pP$ is injective for every prime number $p$.
Then $nP\cap U=nU$ for every positive integer $n$, and $U\subset P$ is pure as an inclusion of abelian groups.
\end{lemma}

\begin{proof}
Let $p$ be a prime and let $v\in P$ with $pv\in U$.
The class of $pv$ in $U/pU$ maps to zero in $P/pP$, so by injectivity $pv=pu$ for some $u\in U$.
Since $P$ is torsion-free, $v=u\in U$.
Thus divisibility by a prime descends from $P$ to $U$.

Now let $n\ge 1$ and let $v\in P$ with $nv\in U$.
Write $n=p_1p_2\cdots p_s$ as a product of primes.
Applying the first paragraph to the prime $p_1$ and the element $p_2\cdots p_sv$, then to $p_2$ and $p_3\cdots p_sv$, and so on, we get $v\in U$.
Hence $nP\cap U=nU$.

It remains to treat a system $Lc=\beta$, where $L$ is an integer matrix, $\beta$ has entries in $U$, and $c$ is a solution with entries in $P$.
The Smith normal form gives integer matrices $X$ and $Y$, invertible over $\Z$, such that $XLY$ is diagonal, with positive diagonal entries $\delta_1,\dots,\delta_\rho$ followed by zeros.
Put $c'=Y^{-1}c$ and $\beta'=X\beta$, so that $(XLY)c'=\beta'$ and $\beta'$ has entries in $U$.
For $i\le\rho$ we have $\delta_ic'_i=\beta'_i\in U$, hence $c'_i\in U$ by the second paragraph.
For $i>\rho$ the equation reads $0=\beta'_i$.
So the vector $c''$ with entries $c'_1,\dots,c'_\rho$ followed by zeros has entries in $U$ and satisfies $(XLY)c''=\beta'$.
Then $Yc''$ is a solution of the original system with entries in $U$.
\end{proof}

The hypothesis on $U/pU\to P/pP$ will be checked geometrically.
It is enough that the map stays injective after tensoring with an algebraic closure $\overline{\F}_p$.
This is the case when $U\otimes\overline{\F}_p$ is reduced and the image of $\Spec(P\otimes\overline{\F}_p)$ is dense in $\Spec(U\otimes\overline{\F}_p)$: an element of the kernel vanishes at every point of the image, hence at every point, and a function on a reduced affine scheme that vanishes at every point is zero.

\subsection{Complete intersection fibers and a tangent criterion}\label{sec:src:14.8}

The first two families are defined by conditions under which the law scheme $\mathcal H_r$ can be controlled near the fibers of $C$, for every $r$.
In both cases we show that a neighborhood of the fiber in $\mathcal H_r$ is smooth over the integers and that the split laws are dense in it.
For the first family this follows from the shape of the equations of the fiber.
For the second family it is derived from a tangent space condition over the residue field.

A finite algebra over a field is a complete intersection when, near each of its points, it is defined in affine space by as many equations as there are coordinates.
The formal definition is as follows.

\begin{definition}\label{src:14.8:def1}
Let $k$ be a field and let $Z_k=\Spec k[x_1,\dots,x_n]/I_k$ be a finite subscheme of the affine space $\A^n_k$.
Its points are the finitely many maximal ideals $\mathfrak n\supseteq I_k$, which we call the support points.
At each of them the local ring of $\A^n_k$ is regular of dimension $n$.
We say that $Z_k$, or the algebra $k[x_1,\dots,x_n]/I_k$, is a local complete intersection over $k$ if at every support point $\mathfrak n$ the ideal $I_{k,\mathfrak n}$ is generated by a regular sequence, which then has length $n$.
We abbreviate this to lci.
\end{definition}

A finite algebra is the product of its localizations at the support points, so the condition says that each local factor of the algebra is a complete intersection.
For example $k[x,y]/(x^2,y^2)$ is lci, and so is $k[x_1,\dots,x_n]/(f_1,\dots,f_n)$ whenever it has finite dimension over $k$.
The algebra $k[x,y]/(x^2,xy,y^2)$ is not lci, because the ideal $(x^2,xy,y^2)$ cannot be generated by two elements at the origin.

The definition refers to a presentation of the algebra by $n$ coordinates, that is, to an embedding of $Z_k$ in a smooth affine scheme.
As usual the condition does not depend on the embedding.
One way to see this is the following.
Take any presentation of a finite local algebra by $n$ affine coordinates and complete the ambient regular local ring.
After a change of coordinates in the completion, the redundant coordinates can be eliminated, and this leaves a minimal presentation.
Two minimal presentations obtained in this way differ by an invertible formal change of coordinates.
Regular sequences, and the number of generators that the ideal requires, descend from the completion.
So for every presentation the condition says the same thing: in the given smooth ambient local ring of dimension $n$, the ideal is generated by a regular sequence of length $n$.

The first theorem says that complete intersection fibers at the maximal ideals of $A$ are enough for the optimal rate.
The hypothesis bounds neither the length of the fibers nor the number of generators they need.

\begin{headline}
\begin{theorem}\label{src:14.8:thm1}
Let $C$ be a finite free commutative associative unital algebra of rank $r$ over a nonzero commutative ring $A$.
Suppose every geometric maximal fiber of $C$ is a finite local complete intersection scheme over its geometric residue field; equivalently, each local algebra factor of each such fiber is a complete intersection.
Then for every fixed order $m\ge 3$,
\[
  \tR_A(M_C^{(m)})=r .
\]
There is no bound on the length or on the embedding dimension.
\end{theorem}
\end{headline}

The idea of the proof is to treat all complete intersection laws at once.
They form a subset $\mathcal H_r^{\mathrm{ci}}$ of the law scheme, and we show that this subset is open and smooth over $\Z$.
Smoothness holds because the $n$ equations of a complete intersection can be lifted in any way along an infinitesimal extension of the base, and the lifted equations still define a free algebra of rank $r$; the Koszul complex is what guarantees freeness.
The same freedom allows us to add general affine linear terms to the equations, after which the solutions are distinct points.
So the split laws are dense among the complete intersection laws in every characteristic.
A scheme that is smooth over $\Z$ has torsion-free coordinate rings and reduced fibers.
Together with density this makes the map from a chart of $\mathcal H_r^{\mathrm{ci}}$ to the ring of split parameters injective modulo every prime, and \cref{src:14.8:lem1} gives purity.

\begin{proof}
If $r=1$ then $C=A\cdot 1$ and the claim is immediate.
Let $r\ge 2$ and put $n=r-1$.

\medskip\noindent
Step 1. The law scheme as a family of finite subschemes of affine space.
Let $\mathcal C$ be the universal algebra over $H_r$; it is free with basis $e_0=1,e_1,\dots,e_n$.
Since the $e_i$ form a basis, the homomorphism $H_r[x_1,\dots,x_n]\to\mathcal C$ that sends $x_i$ to $e_i$ is surjective.
Let $I$ be its kernel, and let $Z=\Spec\mathcal C$ be the universal scheme of length $r$.
It is a closed subscheme of the relative affine space of dimension $n$ over $\mathcal H_r$, with ideal $I$, and it is finite and flat over $\mathcal H_r$.
In this way $\mathcal H_r$ is the chart of $\Hilb^r(\A^{r-1})$ on which the monomials $1,x_1,\dots,x_{r-1}$ form a basis of the quotient: the universal finite free law is generated as an algebra by these $r-1$ basis elements.

Let $k$ be a field and consider a point of $\mathcal H_r$ with values in $k$.
We write $Z_k\subset\A^n_k$ for the corresponding fiber of $Z$ and $I_k\subset k[x_1,\dots,x_n]$ for its ideal.
Since the universal quotient $\mathcal C$ is flat over $H_r$, the sequence
\[
  0\longrightarrow I\otimes_{H_r}k\longrightarrow k[x_1,\dots,x_n]\longrightarrow\mathcal C\otimes_{H_r}k\longrightarrow 0
\]
is exact.
So $I_k=I\otimes_{H_r}k$: reducing the universal ideal to a field gives the ideal of the fiber.

Let $\mathcal H_r^{\mathrm{ci}}\subset\mathcal H_r$ be the set of points whose geometric fiber is lci.
We prove that $\mathcal H_r^{\mathrm{ci}}$ is open in $\mathcal H_r$, that it is smooth over $\Z$, and that the split laws are dense in each of its geometric fibers.

\medskip\noindent
Step 2. The set $\mathcal H_r^{\mathrm{ci}}$ is open.
Put $S=H_r[x_1,\dots,x_n]$, and for a point $z$ of $Z\subset\Spec S$ with residue field $\kappa(z)$ put
\[
  \mu(z)=\dim_{\kappa(z)}I\otimes_S\kappa(z).
\]
By Nakayama's lemma $\mu(z)$ is the least number of generators of the universal ideal $I$ in the local ring of $z$.

Take a point of $\mathcal H_r$ with values in a field $k$, lying over $y\in\mathcal H_r$, and a point $z'$ of $Z_k$ with image $z\in Z$.
The local ring of $\A^n_k$ at $z'$ is regular of dimension $n$, and the ideal of $Z_k$ in it has finite colength.
Such an ideal is generated by a regular sequence if and only if it is generated by $n$ elements.
Indeed, a regular sequence that generates an ideal of finite colength in a local ring of dimension $n$ has length $n$.
Conversely, in a regular local ring of dimension $n$, any $n$ elements that generate an ideal of finite colength form a system of parameters and hence a regular sequence.
So the fiber $Z_k$ is a complete intersection at $z'$ exactly when its ideal is generated by $n$ elements locally at $z'$.
By Nakayama's lemma again, the least number of local generators of $I_k$ at $z'$ is the dimension of $I_k\otimes_{k[x_1,\dots,x_n]}\kappa(z')$ over $\kappa(z')$.
Since $I_k=I\otimes_{H_r}k$, this vector space is $I\otimes_S\kappa(z')$, which is the extension of $I\otimes_S\kappa(z)$ to the larger field $\kappa(z')$.
Its dimension is therefore $\mu(z)$.
Thus $Z_k$ is a complete intersection at $z'$ if and only if $\mu(z)\le n$, that is, if and only if the universal ideal admits $n$ generators locally at $z$.

Two consequences follow.
Firstly, the condition depends only on $z$, so the number of generators can be computed after any algebraic extension of the residue field.
A point $y$ lies in $\mathcal H_r^{\mathrm{ci}}$ if and only if $\mu(z)\le n$ for every point $z$ of $Z$ over $y$, and this is also equivalent to the fiber of $Z$ over $\kappa(y)$, or over any field containing $\kappa(y)$, being lci.
Secondly, the function $\mu$ is upper semicontinuous on $\Spec S$, because the least number of local generators of a coherent module is upper semicontinuous.
So the set of $z\in Z$ with $\mu(z)\le n$ is open in $Z$.
Its complement is closed in $Z$.
Since $Z$ is finite over $\mathcal H_r$, the image of this closed subset in $\mathcal H_r$ is closed.
The complement of the image is the set of points of the base at which every point of the fiber is lci, that is, $\mathcal H_r^{\mathrm{ci}}$.
Hence $\mathcal H_r^{\mathrm{ci}}$ is open.

\medskip\noindent
Step 3. Equations for a complete intersection over a field.
Let $k$ be a field and let $Z_k\subset\A^n_k$ be a finite lci subscheme with ideal $I_k$.
We claim that there are polynomials $f_1,\dots,f_n\in I_k$ that generate $I_k$ locally at every support point.
At a support point $\mathfrak n$, the conormal vector space $I_{k,\mathfrak n}/\mathfrak nI_{k,\mathfrak n}$ is spanned by $n$ elements, since $I_{k,\mathfrak n}$ is generated by $n$ elements; it equals $I_k/\mathfrak nI_k$.
Choose polynomials $g^{\mathfrak n}_1,\dots,g^{\mathfrak n}_n\in I_k$ whose classes span it.
By the Chinese remainder theorem there is, for each support point $\mathfrak n$, a polynomial $c_{\mathfrak n}$ that is congruent to one modulo $\mathfrak n$ and to zero modulo every other support point.
Put $f_i=\sum_{\mathfrak n}c_{\mathfrak n}g^{\mathfrak n}_i$.
Then $f_i\equiv g^{\mathfrak n}_i$ modulo $\mathfrak nI_k$ for every support point $\mathfrak n$, so the classes of $f_1,\dots,f_n$ span $I_k/\mathfrak nI_k$.
By Nakayama's lemma in the local ring at $\mathfrak n$, they generate $I_{k,\mathfrak n}$.

Next we choose a polynomial $h$ that vanishes at no support point and such that $f_1,\dots,f_n$ generate $I_k$ on the open set $h\ne 0$.
The finitely generated module $I_k/(f_1,\dots,f_n)$ vanishes at each support point, so its annihilator is not contained in any of the support maximal ideals.
Prime avoidance gives an element $h$ of this annihilator that lies outside all of them.
Then $hI_k\subset(f_1,\dots,f_n)$.
Put
\[
  S_k=k[x_1,\dots,x_n,h^{-1}].
\]
In $S_k$ the polynomials $f_i$ generate the extension of $I_k$.

The Koszul complex of $f_1,\dots,f_n$ over $S_k$ is acyclic in positive degrees.
This can be checked locally at each prime of $S_k$.
A prime that contains the ideal is the extension of a support point $\mathfrak n$, and at $\mathfrak n$ the $f_i$ are $n$ generators of $I_{k,\mathfrak n}$, hence a regular sequence by Step 2; the Koszul complex of a regular sequence is acyclic in positive degrees.
At every other prime at least one of the $f_i$ is a unit, and then the Koszul complex is exact.

\medskip\noindent
Step 4. The set $\mathcal H_r^{\mathrm{ci}}$ is smooth over $\Z$.
We verify the infinitesimal lifting property.
Let $R'\to R$ be a surjection of Artinian local rings with the same residue field $k$, and let $\mathfrak m'$ be the maximal ideal of $R'$.
Suppose given a law over $R$, that is, a point of $\mathcal H_r$ with values in $R$, whose residue algebra over $k$ is a scheme $Z_k$ as in Step 3.
We want to lift it to a law over $R'$.

Write $C_R=R[x_1,\dots,x_n]/I_R$ for the algebra of the given law; it is free over $R$ with basis $1,x_1,\dots,x_n$.
By flatness of this quotient, the ideal $I_R$ reduces surjectively to $I_k$.
Lift the polynomials $f_i$ to elements of $I_R$, and lift $h$ to a polynomial over $R$; we keep the names $f_i$ and $h$ for the lifts.
The image of $h$ in $C_R$ is invertible, because its residue in $C_k=k[x_1,\dots,x_n]/I_k$ is invertible and the maximal ideal of $R$ is nilpotent.
After localizing at $h$, the lifted $f_i$ generate the entire ideal over $R$.
Indeed, let $N$ be the quotient of $I_R[h^{-1}]$ by the ideal generated by the $f_i$.
Since $I_R\otimes_Rk=I_k$, the reduction of $N$ modulo the maximal ideal of $R$ is the quotient of $I_k[h^{-1}]$ by the $f_i$, which is zero by Step 3.
So $N$ equals its product with the maximal ideal of $R$, and $N=0$ because this ideal is nilpotent.

Now lift the polynomials $f_i$ and $h$ over $R$ arbitrarily to polynomials $f_i'$ and $h'$ over $R'$, and form the candidate quotient
\[
  C'=R'[x_1,\dots,x_n,1/h']/(f_1',\dots,f_n').
\]
Its residue quotient $C'\otimes_{R'}k=S_k/(f_1,\dots,f_n)$ is the coordinate ring of the given scheme $Z_k$ of length $r$, because the $f_i$ generate $I_k$ in $S_k$ and $h$ is invertible on $Z_k$.

The algebra $C'$ is finite over $R'$.
To see this, take the $r$ monomials $1,x_1,\dots,x_n$, whose residues form a basis of $C'\otimes_{R'}k$, and let $L$ be their $R'$-span in $C'$.
Since these residues span, $C'/L=\mathfrak m'(C'/L)$, and since $\mathfrak m'$ is nilpotent, $C'=L$.

Moreover $C'$ is free on these monomials.
Let $K$ be the Koszul complex of the lifted equations $f_1',\dots,f_n'$ over $R'[x_1,\dots,x_n,1/h']$.
Its terms are flat over $R'$, because a localization of a polynomial ring over $R'$ is flat over $R'$.
By this flatness, the finite filtration of $K$ by the powers of $\mathfrak m'$ has associated graded complex
\[
  K_k\otimes_k\operatorname{gr}_{\mathfrak m'}R',
\]
where $K_k$ is the residue Koszul complex, that is, the Koszul complex of the $f_i$ over $S_k$.
Since $K_k$ is acyclic in positive degrees by Step 3, so is each graded piece, and therefore so is $K$, by induction along the finite filtration.
Thus $K$ is a resolution of $C'$ by flat $R'$-modules.
Reducing it modulo $\mathfrak m'$ computes the Tor groups of $C'$, and we get
\[
  \operatorname{Tor}_1^{R'}(C',k)=0 .
\]
Consider the surjection $R'^{\,r}\to C'$ given by the chosen monomials, and let $N'$ be its kernel.
Tensoring with $k$ and using the vanishing of Tor, we find that $N'\otimes_{R'}k$ is the kernel of $k^r\to C'\otimes_{R'}k$, which is zero because the residues of the monomials are a basis.
So $N'=\mathfrak m'N'$, and $N'=0$ by Nakayama's lemma.
Hence $C'$ is free of rank $r$ over $R'$ on the monomials $1,x_1,\dots,x_n$.
In particular the images of the coordinates generate $C'$ as an algebra, and the inverse of $h'$ is not needed as a further generator: the selected monomials already span $C'$ as an $R'$-module.

The reduction of $C'$ to $R$ is the original quotient $C_R$, because over $R$ the $f_i$ generate the localized ideal $I_R[h^{-1}]$ and $h$ is a unit in $C_R$.
So the structure constants of $C'$ in the basis $1,x_1,\dots,x_n$ are a point of $\mathcal H_r$ with values in $R'$ that lifts the given law, in the same basis chart.

This construction works for every surjection of Artinian local rings and every law over $R$ whose residue point lies in $\mathcal H_r^{\mathrm{ci}}$.
It uses that the residue algebra is lci over the residue field $k$ itself, which follows from the lci property of the geometric fiber by the count of generators in Step 2.
By the infinitesimal criterion for smoothness of a morphism of finite presentation, tested on Artinian local rings, the lci locus $\mathcal H_r^{\mathrm{ci}}$ is smooth over $\Z$.
In particular the coordinate ring of each affine open subset of $\mathcal H_r^{\mathrm{ci}}$ is torsion-free, and the geometric fibers of $\mathcal H_r^{\mathrm{ci}}$ over $\Spec\Z$ are reduced.

\medskip\noindent
Step 5. The split laws are dense in each geometric fiber of $\mathcal H_r^{\mathrm{ci}}$.
Let $k$ be an algebraically closed field of arbitrary characteristic, and fix a point of $\mathcal H_r^{\mathrm{ci}}$ with values in $k$, with scheme $Z_k$.
Choose $f_i$ and $h$ as in Step 3 and perturb the equations to
\[
  F_i=f_i+\sum_ja_{ij}x_j+b_i ,
\]
where the $a_{ij}$ and $b_i$ are independent parameters.
We keep the open set $h\ne 0$.

Let $B=k[[a_{ij},b_i]]$ be the complete local ring of the parameters.
For each power of its maximal ideal, the quotient of $B$ by this power is an Artinian local ring with residue field $k$, and modulo the maximal ideal the $F_i$ reduce to the $f_i$.
The finiteness and Koszul arguments of Step 4 apply to the quotient defined by the $F_i$ on the open set $h\ne 0$ over each of these rings.
They give free algebras of rank $r$ with the monomial basis $1,x_1,\dots,x_n$, and these algebras are compatible with each other.
Their inverse limit is a free $B$-algebra of rank $r$, and it is a family of laws over $B$: the fixed bases identify the limit module with $B^r$, and the compatible structure constants define the multiplication and show that the images of the coordinates generate it.
Its specialization at the closed point of $\Spec B$ is $Z_k$.
In this algebra the images of the coordinates satisfy the equations $F_i=0$, and $h$ is invertible.
Both facts can be seen in the compatible quotients; the second also follows from the fact that multiplication by $h$ is invertible modulo the maximal ideal of $B$.

The generic fiber of this family is geometrically reduced.
We verify this with no restriction on the characteristic.
Consider the polynomial parameter ring $k[a_{ij},b_i]$ and the incidence scheme of points $(x,a,b)$ with $F_1=\dots=F_n=0$ and $h(x)\ne 0$.
The equations $F_i=0$ eliminate the $b_i$, so the incidence scheme is isomorphic to the open subset $h\ne 0$ of the affine space with coordinates $(x,a)$.
Its dimension is $n+n^2$, which is also the dimension of the parameter space.
The relative Jacobian determinant of the $F_i$ with respect to $x$ is $\det(J_f(x)+(a_{ij}))$, where $J_f$ is the Jacobian matrix of the $f_i$.
The bad locus where it vanishes is a proper closed subset of the incidence scheme, because the determinant contains the product of the diagonal parameters $a_{11}a_{22}\cdots a_{nn}$ with coefficient one.
The dimension of the bad locus, and therefore the dimension of the closure of its image in the parameter space, is smaller than the dimension of the parameter space.
Hence over the generic parameter field
\[
  K_0=k(a_{ij},b_i)
\]
every solution in the open set $h\ne 0$ has invertible Jacobian matrix.
By the Jacobian criterion the scheme of solutions is \'etale of relative dimension zero over $K_0$.
It is affine and of finite type over a field, so it is finite \'etale; at this point it could still be empty.
Now embed $K_0$ in $\Frac B$.
The generic fiber of our family of rank $r$ is a quotient of the solution algebra extended to $\Frac B$, since the equations hold in it, the images of the coordinates generate it, and $h$ is invertible in it.
In particular the solution algebra is not zero.
Its quotient is again finite \'etale, because a quotient of a finite product of finite separable field extensions is the product of some of the factors.
This proves that the generic fiber is geometrically reduced.

Consequently each lci point is a specialization of the locus of distinct points in its geometric law chart.
In detail, the laws whose algebra is \'etale form an open subset of the law scheme over $k$.
The family over $B$ is a morphism from $\Spec B$ to this law scheme which sends the closed point to the chosen lci point and the generic point into the open subset of \'etale laws.
So the chosen point lies in the closure of the open set of \'etale laws, and the points of this open set with values in the algebraically closed field $k$ are the split laws.
The points with values in $k$ are dense in the fiber of $\mathcal H_r^{\mathrm{ci}}$ over $k$, and each of them lies in the closure of the split laws.
Thus the split laws are dense in every geometric fiber of $\mathcal H_r^{\mathrm{ci}}$, and hence in every nonempty open subset of such a fiber.

\medskip\noindent
Step 6. Pure descent.
Let $\mathfrak m$ be a maximal ideal of $A$.
Over the local ring $A_{\mathfrak m}$ the algebra $C_{\mathfrak m}$ has a free basis whose first element is the unit, as in \cref{sec:src:4.1}.
Its structure constants are a homomorphism $H_r\to A_{\mathfrak m}$.
The image $y$ of the closed point of $\Spec A_{\mathfrak m}$ lies in $\mathcal H_r^{\mathrm{ci}}$, by the hypothesis on the geometric fiber at $\mathfrak m$ and Step 2.
Since $\mathcal H_r^{\mathrm{ci}}$ is open, there is a principal open neighborhood $D(g)$ of $y$ in the law scheme, with $g\in H_r$, that is contained in $\mathcal H_r^{\mathrm{ci}}$.
The element $g$ maps to a unit of the local ring $A_{\mathfrak m}$, so the law of $C_{\mathfrak m}$ is a specialization of the universal law over $H_r[1/g]$.

The parameter map of the split laws induces
\[
  H_r[1/g]\longrightarrow P_r[1/\operatorname{image}(g)],
\]
with $P_r$ as in \cref{sec:src:4.1}.
The source ring is torsion-free and has reduced geometric fibers over $\Spec\Z$ by Step 4.
The split configurations with $g\ne 0$ are dense in every nonempty geometric fiber of $D(g)$ by Step 5, and every split law comes from a point of $\Spec P_r$.
Over an algebraic closure of $\Q$ or of $\F_p$, an element of the kernel of the parameter map therefore vanishes on a dense set, and it must be zero because the geometric fiber of the chart is reduced.
Thus the parameter map is injective over $\Q$ and modulo every prime number $p$; when a fiber of the source is empty the injection is vacuous.
The integral map is injective because the source is torsion-free.
The target is a localization of a polynomial ring over $\Z$, and it is torsion-free as well.

By \cref{src:14.8:lem1} this inclusion is pure as an inclusion of abelian groups:
\[
  nP_r[1/\operatorname{image}(g)]\cap H_r[1/g]=nH_r[1/g]\qquad\text{for every positive integer }n,
\]
and finite systems of linear equations with integer coefficients descend.
Now apply \cref{src:2.5} to the universal multiplication tensor over the chart $H_r[1/g]$.
Its rank over the split parameter ring is at most $r$, because the algebra there is the direct product of $r$ copies of the coefficient ring.
So its rate over the chart $H_r[1/g]$ is at most $r$.
Specializing to $C_{\mathfrak m}$ over $A_{\mathfrak m}$ gives $\tR_{A_{\mathfrak m}}(M_{C_{\mathfrak m}}^{(m)})\le r$.
This holds at every maximal ideal, and the formula of \cref{src:3.1}, which expresses the rate over $A$ as a maximum over all localizations at maximal ideals, gives $\tR_A(M_C^{(m)})\le r$.
The lower bound \eqref{eq:src:4.1}, which comes from the flattening at the unit, gives the opposite inequality.
\end{proof}

In the proof of \cref{src:14.8:thm1} the complete intersection hypothesis served to establish two facts about the law scheme near the fibers of $C$: it is smooth over $\Z$, and the split laws are dense in it.
The second theorem reaches the same conclusion from a hypothesis that is stated over the residue fields only.
For an algebraically closed field $K$, consider the law scheme $\Spec(H_r\otimes K)$ over $K$.
We call it the full law scheme over $K$, because it may fail to be reduced and may have irreducible components other than the split closure $S_r(K)$.
The hypothesis is that each fiber, which is assumed smoothable, is a nonsingular point of this full scheme.
It can be tested by linear algebra: the Zariski tangent space of the law scheme at a law is the space of solutions of the linearized associativity equations, and the hypothesis says that this space has dimension $d_r$.
The difficulty in the proof is arithmetic.
In residue characteristic $p$ the hypothesis concerns only the fiber of $\mathcal H_r$ over $p$, and we have to show that $\mathcal H_r$ is smooth over $\Z_{(p)}$ at the point in question.

\begin{theorem}\label{src:14.8:thm2}
Let $C$ be a finite free commutative associative unital algebra of rank $r$ over a nonzero commutative ring $A$.
The conclusion of \cref{src:14.8:thm1}, namely $\tR_A(M_C^{(m)})=r$ for every fixed order $m\ge 3$, holds at arbitrary length under the following different hypothesis: every geometric maximal fiber of $C$ is smoothable and is a nonsingular point of the full law scheme $\mathcal H_r$ over its field, and not only of the reduced split closure.
Equivalently, one may check at every such smoothable fiber that the Zariski tangent space of the full law scheme over the field has dimension exactly $d_r=r(r-1)$.
\end{theorem}

The idea is to find, around the law of each localization of $C$, an affine chart of the law scheme that is smooth over $\Z_{(p)}$ and consists of smoothable laws only.
In such a chart the split laws are dense in both fibers, and the descent at the end of the previous proof applies without change.
In residue characteristic zero the chart exists because a nonsingular point lies on one irreducible component only.
In residue characteristic $p$ we compare the law scheme with the closure $X_r$ of the split laws over $\Z$.
This closure passes through the point and its dimension there exceeds by one the dimension of the fiber over $p$.
That forces the local ring of $\mathcal H_r$ at the point to be regular and flat over $\Z_{(p)}$.

\begin{proof}
The case $r=1$ is immediate as before, so let $r\ge 2$.

\medskip\noindent
Step 1. The two forms of the hypothesis agree.
Let $K$ be an algebraically closed field.
The split orbit is the open locus of finite \'etale laws in the law scheme over $K$.
It is open and irreducible, so its closure $S_r(K)$ is an irreducible component of the law scheme, of dimension $d_r$.
Let $x$ be a smoothable point with values in $K$.
The split component passes through $x$ and gives local dimension at least $d_r$ at this closed point, and the embedding dimension of the local ring at $x$ equals the dimension of the Zariski tangent space.
So if the tangent space of the full law scheme at $x$ has dimension $d_r$, then the local ring at $x$ has embedding dimension at most its dimension, and $x$ is a nonsingular point of the full law scheme.
Conversely, let $x$ be a nonsingular point of the full law scheme that lies on the split component.
Its local ring is regular, hence a domain, so the split component is the only component through $x$; the local ring has dimension $d_r$, and the tangent space has dimension $d_r$ too.

\medskip\noindent
Step 2. Localization, and the case of residue characteristic zero.
Let $\mathfrak m$ be a maximal ideal of $A$.
Localize at $\mathfrak m$ and choose a basis of $C_{\mathfrak m}$ whose first element is the unit.
Let $x\in\mathcal H_r$ be the point of the residue law, that is, the image of the closed point of $\Spec A_{\mathfrak m}$.
It lies in the law scheme over the prime field of $\kappa(\mathfrak m)$, which is $\Q$ or $\F_p$.
The geometric fiber of $C$ at $\mathfrak m$ is a point over $x$ with values in an algebraically closed field, and by hypothesis it is a nonsingular point of the law scheme over that field.
This descends: the law scheme over the prime field is smooth at the underlying residue point $x$.
Indeed smoothness over a field can be tested after an extension of the field, and over an algebraically closed field a scheme of finite type is smooth at a closed point when the point is nonsingular.
Likewise $x$ lies on the split component over the prime field, because the equations of that component vanish on every smoothable law.

Suppose that $\kappa(\mathfrak m)$ has characteristic zero.
Then every prime number is a unit in $A_{\mathfrak m}$, so the local base is a $\Q$-algebra and we work over $\Q$.
The nonsingular locus of the law scheme over $\Q$ is regular, so its irreducible components are pairwise disjoint, and each of them is open and closed in it.
The component through $x$ is contained in the split component, because $x$ lies on the split component and a nonsingular point lies on one irreducible component only.
Hence there is an affine open neighborhood of $x$ in the nonsingular locus that is contained in the split component, and every fiber law in it is smoothable.
The morphism from $\Spec A_{\mathfrak m}$ to the law scheme sends the closed point to $x$, so its image lies in this neighborhood, and every geometric prime fiber of $C_{\mathfrak m}$ is smoothable.
A smoothable fiber has rate $r$ over its field; this follows from \cref{src:3.8}, as explained in \cref{sec:src:4.1}, and the rate over a field does not change when the field is extended.
The formula of \cref{src:3.3} for algebras over a field, which gives the rate as a maximum over the prime fibers, then yields $\tR_{A_{\mathfrak m}}(M_{C_{\mathfrak m}}^{(m)})\le r$.
Alternatively the purity argument for the parameter map in Step 6 of the proof of \cref{src:14.8:thm1} can be repeated for this chart over the field $\Q$, with the same result.

\medskip\noindent
Step 3. In residue characteristic $p>0$ the law scheme is smooth over $\Z_{(p)}$ at $x$.
Suppose that $\kappa(\mathfrak m)$ has characteristic $p>0$.
The other prime numbers are units in $A_{\mathfrak m}$, so the local base is an algebra over $\Z_{(p)}$, and we work over $\Z_{(p)}$.
Put
\[
  h=d_r-\operatorname{trdeg}_{\F_p}\kappa(x).
\]
This is the dimension of the local ring at $x$ of the split component over $\F_p$.
By the nonsingularity hypothesis, in the form obtained in Step 2, it is also the dimension and the embedding dimension of the local ring at $x$ of the full law scheme over $\F_p$.

The closure $X_r$ of the split laws over $\Z$ is a closed subscheme of the total law scheme $\mathcal H_r$, since its coordinate ring $U_r$ is a quotient of $H_r$.
The point $x$ lies on $X_r$ because it is smoothable.
The ring $U_r$ is a domain of finite type that contains $\Z$, and its fraction field has transcendence degree $d_r$ over $\Q$, because the generic fiber of $X_r$ is the split closure in characteristic zero.
By the dimension formula of \cref{src:3.6}, the local ring of $X_r$ at $x$ has dimension
\[
  1+d_r-\operatorname{trdeg}_{\F_p}\kappa(x)=h+1 .
\]
Hence the local ring of the total law scheme at $x$, which maps onto it, has dimension at least $h+1$.

The maximal ideal of this total local ring is generated by lifts of $h$ generators of the maximal ideal modulo $p$, together with $p$.
So its embedding dimension is at most $h+1$.
It follows from \cref{src:3.6} that the total local ring is regular, and in particular a domain.
The element $p$ is not zero in it, because $p$ remains nonzero in the local ring of $X_r$ at $x$, which is a domain of characteristic zero.
So the total local ring is torsion-free, and therefore flat, over the discrete valuation ring $\Z_{(p)}$.
A morphism of finite presentation that is flat at a point and has a smooth fiber at that point is smooth at that point.
This proves that $\mathcal H_r$ is smooth over $\Z_{(p)}$ at $x$.

\medskip\noindent
Step 4. A chart around $x$ in which the split laws are dense in both fibers.
Consider the open subset of $\mathcal H_r$ over $\Z_{(p)}$ where the law scheme is smooth over $\Z_{(p)}$, and in it the irreducible component that contains $x$.
This component is open and closed in the smooth locus, because the smooth locus is regular, and it is integral.
Its special fiber is smooth over $\F_p$, so the irreducible components of the special fiber are likewise pairwise disjoint, open and closed.
The split component is defined already over $\F_p$, as the closure of the image of the split parametrization, and it is geometrically irreducible.
Its intersection with our special fiber contains $x$ and is an irreducible component of this smooth special fiber, since the split component is an irreducible component of the law scheme over $\F_p$, as in Step 1.
Remove the other components of the special fiber; they form a closed subset of the relative open set.
In the remaining open set choose a principal affine neighborhood $D(g)$ of $x$ in the law scheme.
It is an integral scheme, smooth over $\Z_{(p)}$, and its special fiber is reduced and lies entirely in the split component.

The split laws are dense in the special fiber of $D(g)$, which is a nonempty open subset of the split component.
So some split law lies in the chart $D(g)$.
The locus of split laws, that is, of laws whose algebra is finite \'etale, is open in the total chart as well.
Being a nonempty open subset of the integral scheme $D(g)$, it contains the generic point, which lies in the generic fiber.
So the generic fiber of $D(g)$ contains a nonempty open set of split laws, and they are dense in this integral generic fiber.

\medskip\noindent
Step 5. Purity and descent.
As in Step 6 of the proof of \cref{src:14.8:thm1}, consider the split parametrization of the chart $D(g)$, a homomorphism from the coordinate ring of $D(g)$ to the corresponding localization of $P_r\otimes\Z_{(p)}$.
It is injective over $\Q$ and modulo $p$, because the fibers of the source are geometrically reduced and the image of the parameters is dense in each of them by Step 4.
Both rings are torsion-free, so the homomorphism itself is injective.
All prime numbers other than $p$ are units in both rings, so for them the hypothesis of \cref{src:14.8:lem1} holds trivially.
The lemma shows that the inclusion is pure as an inclusion of abelian groups.

Over the localization of $P_r\otimes\Z_{(p)}$ the universal multiplication tensor has the split decomposition of rank $r$.
By \cref{src:2.5} its rate over the coordinate ring of $D(g)$ is at most $r$.
The law of $C_{\mathfrak m}$ is a specialization of the universal law over $D(g)$, because $x$ lies in $D(g)$ and $A_{\mathfrak m}$ is a local algebra over $\Z_{(p)}$.
So $\tR_{A_{\mathfrak m}}(M_{C_{\mathfrak m}}^{(m)})\le r$ in residue characteristic $p$ as well.
Since this holds at every maximal ideal of $A$, \cref{src:3.1} gives $\tR_A(M_C^{(m)})\le r$, and \eqref{eq:src:4.1} gives equality.
\end{proof}

\subsection{Small radical squares}\label{sec:src:14.9}

We now leave the law scheme and turn to fibers of a particular shape.
Let $\mathfrak m$ be the radical of a finite local algebra over an algebraically closed field, and suppose that $\mathfrak m^3=0$.
If $V$ is a complement of $\mathfrak m^2$ in $\mathfrak m$, the product of two elements of $V$ lies in $\mathfrak m^2$, and every product that involves an element of $\mathfrak m^2$ is zero.
So the algebra is described by a symmetric bilinear map $V\times V\to\mathfrak m^2$.
When $\dim\mathfrak m^2\le 2$ this amounts to at most two symmetric bilinear forms on $V$.
The dimension of $V$ is the number of generators of the algebra, and it is not bounded.

The proof that such fibers give the rate $r$ rests on a deformation.
Suppose the forms are diagonal in a basis $x_1,\dots,x_v$ of $V$, so that $x_i^2=w_i$ with $w_i\in\mathfrak m^2$ and $x_ix_j=0$ for $i\ne j$.
We change each relation $x_i^2=w_i$ to $x_i^2=w_i+tx_i$.
When $t$ is invertible the algebra splits off $v$ copies of the base ring, and what remains is an algebra whose radical has square zero, which is covered by \cref{src:4.5}.
Three steps turn this into a theorem over an arbitrary ring.
Firstly, the deformation gives a bound over the ring of Laurent polynomials in $t$, and \cref{src:14.9:lem1} carries the bound to $t=0$.
Secondly, two forms can be diagonalized together only generically, and purity lets us pass from the family of diagonalized pairs to the universal family of all pairs; this is \cref{src:14.9:thm1}.
Thirdly, an algebra $C$ over a general ring $A$ does not come with a decomposition into the unit, a complement $V$ and the square of the radical, and the dimension of the square of the radical may jump from one fiber to another.
We deal with this in \cref{src:14.9:thm2} by passing to valuation rings, over which a decomposition of this kind always exists.

The first tool passes from a bound that holds after a parameter $t$ is inverted to a bound at $t=0$.
Its proof is the extraction of a coefficient that was used for \cref{src:3.8}.

\begin{lemma}\label{src:14.9:lem1}
Let $B$ be any nonzero commutative ring.
If $T(t)$ is a tensor of fixed format over $B[t]$ and its asymptotic rank over $B[t,t^{-1}]$ is at most $r$, then $\tR_B(T(0))\le r$.
\end{lemma}

\begin{proof}
Let $m$ be the order of the tensor.
Fix $\epsilon>0$.
Choose a fixed block $k$ and a decomposition of $T(t)^{\otimes k}$ over the Laurent ring into $b$ pure tensors, with $b\le(r+\epsilon)^k$.
Only finitely many negative powers of $t$ occur in the factor vectors.
Clearing them gives
\[
  t^aT(t)^{\otimes k}=\sum_{i=1}^bU_{i1}(t)\otimes\cdots\otimes U_{im}(t)
\]
with $a\ge 0$ and vectors $U_{ij}(t)$ whose entries are polynomials in $t$.
The equality holds in $B[t]$, since localization at the indeterminate is injective over every ring.
Let $d$ be a bound for the degrees in $t$ of the vectors $U_{ij}(t)$.

Take the $N$th tensor power of this identity and compare the coefficients of $t^{aN}$.
The left side is $t^{aN}T(t)^{\otimes kN}$, and its coefficient of $t^{aN}$ is $T(0)^{\otimes kN}$.
The right side is a sum of $b^N$ terms, one for each word of length $N$ in the $b$ summands.
The term of a word is a pure tensor whose $m$ leg vectors are polynomials in $t$ of degree at most $dN$.
To extract its coefficient of $t^{aN}$, expand the first $m-1$ leg vectors into their coefficients, and for each choice of exponents in these legs take in the last leg the coefficient of the remaining exponent.
This expresses the coefficient as a sum of at most $(dN+1)^{m-1}$ pure tensors over $B$.
The degrees of the powered vectors are $O(N)$ because the block and the decomposition were fixed before $N$.
Altogether
\[
  R_B\bigl(T(0)^{\otimes kN}\bigr)\le b^N(dN+1)^{m-1},
\]
which is $b^N$ times a polynomial in $N$.
Taking $kN$th roots and letting $N$ grow gives $\tR_B(T(0))\le b^{1/k}\le r+\epsilon$.
Now let $\epsilon$ decrease to zero.
\end{proof}

The second step treats an algebra that already comes with a decomposition of the required shape, over an arbitrary ring.
In the statement, $W$ plays the part of the square of the radical and $V$ that of a complement.
The elements of $W$ multiply all of $V\oplus W$ to zero, and the product of two elements of $V$ lies in $W$.
So the product is given by $h$ symmetric bilinear forms on $V$, one for each element of a basis of $W$.

\begin{theorem}\label{src:14.9:thm1}
Fix nonnegative integers $v,h$ with $h\le 2$.
Let a finite free unital commutative algebra $D$ over a nonzero ring $B$ have a free decomposition
\[
  D=B\cdot 1\oplus V\oplus W,\qquad\rank V=v,\ \rank W=h,
\]
in which $(V\oplus W)W=0$ and $VV\subseteq W$.
Then its multiplication tensors of every fixed order have asymptotic rank $1+v+h$.
\end{theorem}

The proof follows the plan given at the beginning of this subsection.
The algebras of this shape are the specializations of one universal algebra, defined over the polynomial ring $U$ on the coefficients of the forms.
Over a larger ring $P$ the forms become diagonal, and the diagonal algebra is deformed and split.
The work lies in showing that $U\subset P$ is pure, which comes down to the fact that one or two general symmetric forms can be diagonalized in every characteristic.

\begin{proof}
If $v=0$ or $h=0$, the product of any two elements of $V\oplus W$ is zero.
Then $D$ is an algebra whose radical has square zero, and it is covered by the theorem on monomial quotients, \cref{src:4.5}.

Otherwise choose bases of $V$ and of $W$, and consider the universal algebra of this form.
It is defined over the polynomial ring $U$ over $\Z$ on the coefficients of $h$ symmetric bilinear forms on a free module of rank $v$, with values in the chosen basis of $h$ elements of $W$.
Arbitrary such coefficients define an associative law, since all products of three radical elements vanish.
The algebra $D$ is the specialization of the universal algebra along the homomorphism $U\to B$ given by its own coefficients.
So it suffices to prove the bound for the rate over $U$ and to specialize.

\medskip\noindent
Step 1. A pure extension over which the forms are diagonal.
There is a parameter extension of $U$, pure as an extension of abelian groups, on which the forms are diagonalized simultaneously.
Namely let
\[
  P=\Z[g_{ij},d_{a,s},1/\det g]\qquad(1\le i,j,a\le v,\ 1\le s\le h),
\]
and map the $s$th universal symmetric matrix to $g^{\mathsf t}\diag(d_{a,s})g$.
Here $g=(g_{ij})$ is a square matrix of indeterminates and $\diag(d_{a,s})$ is the diagonal matrix with entries $d_{1,s},\dots,d_{v,s}$.

Over every algebraically closed field, this parametrization has dense image in the space of one or two symmetric matrices.
For one form, consider the open set of symmetric matrices all of whose leading principal minors are nonzero.
On it the form admits ordinary bilinear orthogonalization with nonzero pivots, which produces a basis in which the form is diagonal.
This works in characteristic two as well: it is the orthogonalization of a symmetric bilinear form, which requires division by its nonzero diagonal pivots only, and no division by two.
For two forms $B_1,B_2$, use the open set where $B_1$ is invertible and $B_1^{-1}B_2$ has distinct eigenvalues.
It is not empty over any algebraically closed field, as the example $B_1=I$ and $B_2$ diagonal with distinct entries shows.
The operator $B_1^{-1}B_2$ is self-adjoint for the nondegenerate symmetric bilinear form $B_1$.
Its eigenvectors for distinct eigenvalues are orthogonal for $B_1$, and they form a basis.
Their diagonal $B_1$-norms are nonzero, because the form is nondegenerate and the basis is orthogonal.
In that basis both forms are diagonal, again with no restriction on the characteristic.

Thus $U\to P$ is injective, and it remains injective modulo every prime number, by density and because the rings are torsion-free.
In detail, for an algebraically closed field $k$ the ring $U\otimes k$ is a polynomial ring and the image of $\Spec(P\otimes k)$ is dense in its spectrum, so $U\otimes k\to P\otimes k$ is injective.
An algebraic closure of $\F_p$ gives injectivity modulo $p$, and an algebraic closure of $\Q$ gives injectivity of $U\to P$ itself, because $U$ is torsion-free.
As in the proof of \cref{src:4.4}, this makes the inclusion $U\subset P$ pure as an inclusion of abelian groups: divisibility by prime powers descends, and the Smith normal form does the rest, which is the content of \cref{src:14.8:lem1}.

\medskip\noindent
Step 2. A deformation of the diagonal law.
Over $P$ change the basis of $V$ by the invertible matrix $g$, so that the forms are diagonal.
Write the resulting generators as $x_1,\dots,x_v$.
Then $x_i^2=w_i\in W$, the products of distinct generators are zero, and the products of $W$ with any radical element are zero.
With a parameter $t$, deform only the squares:
\[
  x_i^2=w_i+tx_i .
\]
This is still an associative commutative unital law over $P[t]$.
Every triple of radical basis elements that involves two distinct generators, or an element of $W$, has the same zero products as before, whichever way it is bracketed.
For a triple that consists of one generator repeated three times, associativity holds directly.

On inverting $t$ there are orthogonal idempotents
\[
  u_i=x_i/t+w_i/t^2\qquad(1\le i\le v).
\]
Indeed $u_i^2=u_i$, $u_iu_j=0$ for $i\ne j$, $u_iW=0$, and $u_ix_j=\delta_{ij}tu_i$.
For the first identity, the terms that contain $w_i$ as a factor vanish, so $u_i^2=x_i^2/t^2=(w_i+tx_i)/t^2=u_i$; the others are checked in the same way.
Each $P[t,t^{-1}]u_i$ is an ideal that is free of rank one.
The complementary idempotent $u_0=1-\sum_iu_i$ gives the complementary factor, which has as a free basis $u_0$ and the basis of $W$.
Freeness and spanning can be seen explicitly: the old generators satisfy $x_i=tu_i-w_i/t$, so this is an invertible change of basis.
The complementary factor is the algebra of rank $h+1$ over $P[t,t^{-1}]$ whose radical $W$ has square zero.

\medskip\noindent
Step 3. The bound and its descent.
By Step 2, the multiplication tensor of the deformed law over the Laurent ring $P[t,t^{-1}]$ is the direct sum of $v$ scalar multiplication tensors and the multiplication tensor of the factor whose radical has square zero.
A scalar multiplication tensor has rank one, and the last tensor has rate $h+1$ by \cref{src:4.5}.
Asymptotic rank is subadditive under direct sum.
To see this for two tensors $T_1,T_2$ with rates $\rho_1,\rho_2$, fix $\epsilon>0$ and a constant $c$ such that the rank of the $j$th power of $T_i$ is at most $c(\rho_i+\epsilon)^j$ for all $j$.
The $N$th power of $T_1\oplus T_2$ expands binomially into a direct sum in which, for each $j$, the tensor $T_1^{\otimes j}\otimes T_2^{\otimes(N-j)}$ occurs $\binom Nj$ times up to the order of the factors.
Its rank is therefore at most $c^2(\rho_1+\rho_2+2\epsilon)^N$.
Applying this repeatedly, we find that the rate of the deformed law over $P[t,t^{-1}]$ is at most $v+h+1$.

The Laurent specialization lemma, \cref{src:14.9:lem1}, gives the same upper bound at $t=0$, over $P$.
At $t=0$ the law is the universal law extended to $P$, written in another basis.
Pure descent for abelian groups, \cref{src:2.5}, gives the bound over $U$, and specialization gives it for the original algebra $D$ over $B$.
The flattening at the unit, \eqref{eq:src:4.1}, gives the opposite bound.
\end{proof}

The third step removes the assumption that a decomposition is given.
The algebra $C$ is now arbitrary, and the hypothesis is placed on its geometric fibers.
In contrast with \cref{src:14.8:thm1,src:14.8:thm2}, the hypothesis is required at every prime of $A$ and not only at the maximal ideals.
The reason is that the proof works over valuation rings whose fraction fields lie over arbitrary primes of $A$.

\begin{theorem}\label{src:14.9:thm2}
Let $C/A$ be a finite free commutative associative unital algebra of rank $r$ over an arbitrary nonzero commutative ring.
Suppose every geometric prime fiber is local, with radical $\mathfrak m$ satisfying
\[
  \mathfrak m^3=0,\qquad\dim\mathfrak m^2\le 2 .
\]
The dimension of the square of the radical may vary with the prime.
Then for every fixed order $m\ge 3$,
\[
  \tR_A(M_C^{(m)})=r .
\]
There is no bound on the embedding dimension or on $r$.
The hypothesis is that the entire geometric fiber is local.
It is not enough that each local factor of a disconnected fiber has the stated property.
\end{theorem}

Two reductions bring us to \cref{src:14.9:thm1}.
Firstly, we extend scalars from $A$ to $C$ itself.
After this the algebra has an augmentation, that is, a homomorphism of algebras onto the base ring, and the kernel of the augmentation is a candidate for the radical.
The algebra $C$ need not have an augmentation over $A$, but $C\otimes_AC$ always has one over $C$, namely the multiplication map.
Secondly, we replace the base ring by valuation rings.
Over a valuation ring $O$ with fraction field $K$, a submodule of a finite free module that is cut out by a subspace over $K$ is a free direct summand.
This gives the decomposition into the unit, $V$ and $W$ even when the square of the radical is smaller over the residue field of $O$ than over $K$.

\begin{proof}
Step 1. Extension of scalars to $C$.
The algebra $C$ is finite free of positive rank over $A$, so $A\to C$ is faithfully flat and hence pure.
Extend scalars along this map.
The multiplication tensor becomes that of the $C$-algebra $C\otimes_AC$.
This algebra has an augmentation to $C$, given by the multiplication map $c\otimes c'\mapsto cc'$.
Commutativity ensures that this is a homomorphism of algebras, and it is split by the unit map for the coefficient copy of $C$.
By \cref{src:2.4} it is enough to prove the bound on the rate after this pure extension.

\medskip\noindent
Step 2. Reduction to valuation rings.
We use the local-to-global formula over valuation rings of \cref{sec:src:14.1} for tensors over the coefficient ring $C$.
Fix one of the bounded real seminorms of $C$, and let $O$ be the corresponding valuation ring in the fraction field $K$ of the quotient domain of $C$ by the kernel of the seminorm, as in \cref{src:2.9}.
After base change we obtain the $O$-algebra
\[
  D=C\otimes_AO ,
\]
free of rank $r$, with its split augmentation $D\to O$.
Let $J$ be the kernel of the augmentation, so that $D=O\cdot 1\oplus J$.
The module $J$ is a direct summand of a finite free module, hence it is finite free of rank $r-1$ over the local ring $O$.

\medskip\noindent
Step 3. The kernel of the augmentation over $K$.
The composite $A\to O\to K$ has a prime ideal $\mathfrak p$ as kernel, and $K$ extends the residue field $\kappa(\mathfrak p)$.
After extending $K$ to its algebraic closure the hypothesis applies.
The algebra obtained from $D$ over this algebraic closure is the geometric fiber of $C$ at $\mathfrak p$, extended to a larger algebraically closed field.
Both the locality of the fiber and the conditions on the multiplication of its radical persist under extensions of algebraically closed fields.
Over that algebraically closed field the augmentation is the unique homomorphism of algebras from the finite local algebra to the field.
Its kernel is therefore the radical.
Write $J_K=J\otimes_OK$.
Linear identities and ranks of matrices can be tested after a field extension, so
\[
  J_K^3=0\qquad\text{and}\qquad h=\dim_KJ_K^2\le 2 .
\]
It follows that $J^3=0$ over $O$ itself, because $D$ is torsion-free over the domain $O$.

\medskip\noindent
Step 4. The saturated lattice.
Consider
\[
  W=J\cap J_K^2\subset J_K .
\]
It is a saturated submodule of $J$: an element of $J$ that has a nonzero multiple in $W$ lies in $W$.
We claim that $W$ is a free direct summand of $J$ of rank $h$.
Form the finite matrix of the product map $J\otimes_OJ\to J$ in free bases.
Over a valuation ring a finite matrix has a diagonal form, obtained by the finite procedure in the proof of \cref{src:2.9}: choose a nonzero entry of maximal norm, clear its row and its column, and repeat.
By invertible row and column operations this puts our matrix into a diagonal matrix with exactly $h$ nonzero entries, since $h$ is its rank over $K$.
In the resulting basis of $J_K$, the $K$-span of the columns is the span of the first $h$ coordinate directions, and this span is $J_K^2$.
Its intersection with $J$ is the corresponding free summand over $O$, whether or not the nonzero diagonal entries are units.
This proves the claim.
No hypothesis that the square of the radical has constant rank over the residue field of $O$ was needed.

The submodule $W$ annihilates $J$.
This holds for $J_K^2$ in the generic algebra because $J_K^3=0$, and it descends to $O$ because the modules are torsion-free.

\medskip\noindent
Step 5. Conclusion.
Choose a free complement $V$ of $W$ in $J$.
We have
\[
  D=O\cdot 1\oplus V\oplus W ,
\]
the products of elements of $V$ take values in $W$, which contains the ordinary image $J^2$, and $WJ=0$.
This is the situation of \cref{src:14.9:thm1} with two forms at most, so the multiplication tensor of $D$ has rate $r$ over $O$.
The conclusion holds for the valuation ring of every bounded seminorm of the coefficient ring $C$, including the trivial seminorms, for which the valuation ring is a field.
The local-to-global formula over valuation rings gives a rate of at most $r$ over $C$ for the augmented base extension $C\otimes_AC$.
Pure descent, as in Step 1, returns this bound to $A$.
The flattening at the unit, \eqref{eq:src:4.1}, again gives the opposite inequality.
\end{proof}

\subsection{Radicals with a one-dimensional third power}\label{sec:src:14.10}

The last family allows one more nonzero power of the radical.
For a finite local algebra over a field with radical $\mathfrak m$, the radical Hilbert function is the sequence of the dimensions of the layers $\mathfrak m^j/\mathfrak m^{j+1}$ for $j\ge 0$.
It is $(1,e,h,1)$ when $\mathfrak m^4=0$ and the layers $\mathfrak m/\mathfrak m^2$, $\mathfrak m^2/\mathfrak m^3$ and $\mathfrak m^3$ have dimensions $e$, $h$ and $1$.
Multiplication then induces a bilinear pairing between the first two of these layers, with values in the one-dimensional space $\mathfrak m^3$.
The rank $k$ of this pairing is the new invariant in the statement below.

The proof follows the pattern of \cref{sec:src:14.9}.
Over a valuation ring we split a complement $V$ of the square of the radical into a part of rank $k$ that pairs with $\mathfrak m^2/\mathfrak m^3$ and a part of rank $e-k$ that does not.
The second part is deformed away as before, one generator at a time.
What remains is an algebra of rank $k+h+2$, which is at most ten under our hypotheses, and to it we apply \cref{src:4.3}.
That theorem requires the fibers of the remaining algebra to be smoothable.
For ranks up to seven this is automatic.
For the three shapes of rank eight, nine and ten that occur it is the content of \cref{src:14.10:lem1}, whose proof degenerates the ring of functions on eight, nine or ten suitably chosen points.

\begin{theorem}\label{src:14.10:thm1}
Let $C/A$ be a finite free commutative associative unital algebra of rank $r$ over an arbitrary nonzero commutative ring.
Suppose each geometric prime fiber is local and belongs to one of the following classes:
\begin{enumerate}[label=(\roman*)]
\item its radical $\mathfrak m$ has $\mathfrak m^3=0$ and $\dim\mathfrak m^2\le 2$;
\item its radical Hilbert function is $(1,e,h,1)$ with $1\le h\le 4$, and the multiplication pairing
\[
  (\mathfrak m/\mathfrak m^2)\times(\mathfrak m^2/\mathfrak m^3)\longrightarrow\mathfrak m^3
\]
has rank $k\ge h-1$; equivalently, its right annihilator has dimension at most one.
\end{enumerate}
There is no bound on $e$ or $r$, and the types and the ranks of the pairings may vary with the prime.
Every multiplication tensor of fixed order has asymptotic rank $r$ over $A$.
In particular this includes all geometrically local fibers of Hilbert function $(1,e,2,1)$, and it includes the indicated classes of Hilbert functions $(1,e,3,1)$ and $(1,e,4,1)$.
\end{theorem}

For $h=2$ the condition on the pairing holds automatically.
The pairing is not zero, because the products of elements of $\mathfrak m$ with elements of $\mathfrak m^2$ span $\mathfrak m^3\ne 0$; so $k\ge 1=h-1$.
This is why all fibers with Hilbert function $(1,e,2,1)$ are included.

The proof of the theorem requires smoothability facts for the complementary algebras of bounded size, and we establish them beforehand.
The proof holds in every characteristic.
The cubic coordinates used below are the coordinates of a linear functional on ordinary monomials of degree three; they are not the coefficients of the polynomial obtained by expanding a cubic power.
Thus no multinomial coefficient is divided out.

The lemma concerns algebras $B$ whose radical is built in three layers: a space $X$, then $X^*\oplus Z$, then the line spanned by $l$.
The multiplication puts the part $X^*$ of the second layer in duality with $X$.
In the three cases of the lemma and for general $\Phi$ and $E$, these are the layers of the radical filtration, and the radical Hilbert function is $(1,3,3,1)$, $(1,4,4,1)$ or $(1,3,4,1)$.

\begin{lemma}\label{src:14.10:lem1}
Over any algebraically closed field $F$, let $X$ have dimension $k$ and let $l$ span a one-dimensional space.
Give
\[
  B=F\cdot 1\oplus X\oplus X^*\oplus Z\oplus Fl
\]
a commutative law, with $Z=0$ or $Z=Fz$, as follows:
\begin{equation}\label{eq:S07:law}
  xx'=\Phi(x,x',-)+E(x,x')z+D(x,x')l,\qquad xu=u(x)l\quad(u\in X^*),
\end{equation}
where $\Phi$ is a symmetric trilinear form, $E,D$ are symmetric bilinear forms, with $E$ omitted when $Z=0$, and all other radical products vanish.
Every such law is smoothable if $(k,\dim Z)$ is $(3,0)$, $(4,0)$, or $(3,1)$.
The assertion for the other pairs for which the length is at most seven also follows from \cref{src:A.2}.
\end{lemma}

The idea of the proof is that the algebras \eqref{eq:S07:law} with $D=0$ arise from finite sets of points.
The ring of functions on $n$ distinct points of the affine space $X^*$ is the split algebra $F^n$, and it is filtered by the degree of the polynomials that represent a function.
A filtered algebra degenerates in a flat family to its associated graded algebra, so the graded algebra is smoothable.
We choose the points so that the graded algebra has Hilbert function $(1,k,k,1)$ and its triple product is a prescribed general cubic form $\Phi$.
The choice uses a decomposition of $\Phi$ into $k+1$ cubes of linear forms and two points on each of the $k+1$ lines so obtained, with weights whose moments up to order two cancel.
A ninth point accounts for the extra element $z$.
The form $D$ is removed beforehand by a change of basis.

\begin{proof}
Fix one of these three pairs, and consider the full affine parameter space of the forms $\Phi,E,D$ over $F$, whose coordinates are their coefficients in a basis $x_1,\dots,x_k$ of $X$.
It is integral.
The formula \eqref{eq:S07:law} is an associative law throughout this space, because the only associativity condition on the displayed coefficients is the symmetry of $\Phi$.
The product of three elements $x,x',x''$ of $X$ is $\Phi(x,x',x'')l$ in whichever way it is bracketed, and all other products of three radical elements vanish.

It suffices to show smoothability at the geometric generic point of the parameter space.
Indeed, the closure of the split laws in the law scheme is closed and is defined over $F$.
So if the generic law lies in it, its defining equations vanish identically on the parameter space, and this proves the assertion at every special value of the parameters.
Here we use the second of the two observations made in \cref{sec:src:A} before \cref{src:A.2}: the equations of the split closure over $F$ also define the split closure over any algebraically closed extension field.
We may thus pass freely to field extensions in proving the generic statements that follow.
In particular, coefficients and parameters described as generic are independent transcendental parameters; they are not choices of values in a finite base field.
After such an extension we continue to write $F$ for the algebraically closed field over which we work.

\medskip\noindent
Step 1. Removing the last bilinear form generically.
For generic $\Phi$, the $k$ vectors $\Phi(x_i,x_i,-)$ form a basis of $X^*$.
The determinant that expresses this property is nonzero at the diagonal cubic, the form with $\Phi(x_i,x_i,x_i)=1$ and all mixed entries zero.

Change the lifts of a basis of $X^*$ by multiples of $l$.
That is, replace the subspace $X^*$ of $B$ by the subspace of all $u+c(u)l$, where $c$ is a linear functional on $X^*$.
This leaves the pairing with $X$ unchanged, and it changes $D(x,x')$ to $D(x,x')-c(\Phi(x,x',-))$.
Since the vectors $\Phi(x_i,x_i,-)$ form a basis, there is a functional $c$ with $c(\Phi(x_i,x_i,-))=D(x_i,x_i)$ for all $i$; one solves the linear system given by the determinant above.
This kills all diagonal coefficients of $D$ simultaneously.

Next change the generators $x_i$ further by arbitrary elements of $X^*$, replacing $x_i$ by $x_i+\sigma_i$ with $\sigma_i\in X^*$.
The product of $x_i+\sigma_i$ and $x_j+\sigma_j$ differs from $x_ix_j$ by $(\sigma_j(x_i)+\sigma_i(x_j))l$.
So this changes $D$ by a matrix $S+S^{\mathsf t}$, where $S$ is arbitrary, and it leaves $\Phi$ and $E$ unchanged.
A triangular choice of $S$ kills all the remaining entries of $D$, those off the diagonal.
This works in characteristic two as well, because the diagonal entries were already killed.
Consequently the generic law is isomorphic to the graded law with $D=0$.

\medskip\noindent
Step 2. A decomposition of the generic cubic that is valid in every characteristic.
Write $s=k+1$.
The map
\begin{equation}\label{eq:S07:cubic-map}
  (v_a,\lambda_a)_{a=1}^s\longmapsto\Phi=\sum_{a=1}^s\lambda_av_a^{\otimes 3},\qquad v_a\in X^*,
\end{equation}
to symmetric trilinear arrays is dominant for $k=3,4$ in every characteristic.
Here $v_a^{\otimes 3}$ is the form that sends $(x,x',x'')$ to $v_a(x)v_a(x')v_a(x'')$, and the coordinates of an array are its values on the triples of basis vectors, which we denote by their index triples such as $iij$ or $123$.

To see dominance, take $v_1,\dots,v_k$ to be the coordinate vectors, $v_s$ their sum, and all $\lambda_a=1$, and compute the differential at this point.
Varying the first $k$ scalar coefficients and vectors spans independently all cubic coordinates with a repeated index.
The derivative in the scalar $\lambda_i$ gives the coordinate $iii$, and a variation of $v_i$ toward the coordinate $j$ gives the coordinate $iij$ with coefficient one.
For $k=3$ the one remaining coordinate $123$ is supplied by the derivative in the last scalar $\lambda_s$.
For $k=4$ the four remaining coordinates correspond to omitting one of the four indices.
Modulo the preceding coordinates with a repeated index, the derivatives in the last vector $v_s$ form the matrix $J_4-I_4$, where $J_4$ is the matrix of size four with all entries one and $I_4$ is the identity.
The derivative in the last scalar supplies the column with all entries one.
If the characteristic is not three, $J_4-I_4$ is invertible.
In characteristic three its image is the hyperplane of vectors whose coordinates sum to zero, and the column of ones is outside that hyperplane.
The differential is therefore surjective in all characteristics.
A differential of full rank implies dominance here even in positive characteristic: the dimension of the image is at least the rank of a nonzero Jacobian minor, as follows from the independence of the corresponding differentials in the function field of the parameter space.

We may assume in \eqref{eq:S07:cubic-map} that the $v_a$ span $X^*$, that their only linear relation has all coefficients nonzero, that they are pairwise nonproportional and nonzero, that the $\lambda_a$ are nonzero, and that their quadratic arrays $v_a^{\otimes 2}$ are independent.
These conditions describe a nonempty open subset of the domain; the same basis vectors together with their sum verify the conditions on the vectors.
They therefore hold at the generic point of the domain.
Since \eqref{eq:S07:cubic-map} is dominant, the generic cubic can be represented in this way after a field extension.
Write the relation among the $v_a$, which spans a one-dimensional space, as $\sum_aL_av_a=0$, with all $L_a\ne 0$.

\medskip\noindent
Step 3. Points and weights that realize the cubic.
Choose nonzero scalars $\alpha_a,\beta_a$, with $\alpha_a\ne\beta_a$ for each $a$, such that
\begin{equation}\label{eq:S07:alpha-beta}
  P_a=\alpha_a\beta_a=-\lambda_a/L_a,\qquad\sum_a\frac{L_a(\alpha_a+\beta_a)}{P_a}=0 .
\end{equation}
For existence, choose the sums $b_a=\alpha_a+\beta_a$ on the linear hyperplane displayed in \eqref{eq:S07:alpha-beta}.
This hyperplane projects surjectively onto each coordinate, because all its coefficients are nonzero and $s\ge 2$.
So we can avoid the proper closed sets $b_a^2-4P_a=0$ in characteristic different from two, or $b_a=0$ in characteristic two, and then take for $\alpha_a,\beta_a$ the two roots of $T^2-b_aT+P_a$.
Over an algebraically closed field this is always possible.

Use the $2s$ distinct points $\alpha_av_a,\beta_av_a$ in the affine space of $X^*$, and assign to them the weights
\[
  A_a=\frac{L_a\beta_a}{\alpha_a(\beta_a-\alpha_a)},\qquad B_a=-\frac{L_a\alpha_a}{\beta_a(\beta_a-\alpha_a)} .
\]
For a finite set of weighted points, the moment of order $j$ is the sum of the $j$th tensor powers of the points, multiplied by their weights.
Pairing it with a homogeneous polynomial of degree $j$ on $X^*$ gives the weighted sum of the values of the polynomial at the points.
The zeroth, first, second and third weighted moments on the pair of points belonging to $a$ are respectively
\begin{equation}\label{eq:S07:moments}
  \frac{L_a(\alpha_a+\beta_a)}{P_a},\qquad L_av_a,\qquad 0,\qquad\lambda_av_a^{\otimes 3}.
\end{equation}
These follow from $A_a+B_a=L_a(\alpha_a+\beta_a)/P_a$, $A_a\alpha_a+B_a\beta_a=L_a$, $A_a\alpha_a^2+B_a\beta_a^2=0$ and $A_a\alpha_a^3+B_a\beta_a^3=-L_aP_a=\lambda_a$.
Summing over $a$ and using \eqref{eq:S07:alpha-beta} and the relation $\sum_aL_av_a=0$, we see that the total weights annihilate all polynomials of degree at most two and yield $\Phi$ on homogeneous cubics.

\medskip\noindent
Step 4. The evaluation spaces of the points.
For any finite set of $n$ distinct points, write $V_j\subset F^n$ for the evaluation space of polynomials of total degree at most $j$, that is, the space of functions on the points that are given by such polynomials.
For the $2s$ points just constructed, $V_0$ and $V_1$ have dimensions $1$ and $k+1$.
The reason is that an affine linear polynomial that vanishes at both points of each direction has zero linear part on every $v_a$, and hence it vanishes identically.

The annihilator of $V_2$ in the space of weight vectors is one-dimensional.
In fact, independence of the quadratic arrays forces any annihilating weight vector to have zero quadratic moment on each pair separately.
Its first moments then give a linear relation among the $v_a$, hence a multiple of $(L_a)$.
On each pair, the map from the two weights to the scalar first and second moments is invertible, since $\alpha_a\beta_a(\beta_a-\alpha_a)$ is nonzero.
Therefore the weight vector is forced to be a multiple of the weights of \eqref{eq:S07:moments}, and these already annihilate constants.
Finally the cubic moment is nonzero: independence of the quadratic arrays and the fact that the $v_a$ are nonzero imply, by contracting one leg, that the $v_a^{\otimes 3}$ are independent.
Thus
\[
  \dim V_2=2k+1,\qquad\dim V_3=2k+2=n .
\]

\medskip\noindent
Step 5. From the filtered algebra of functions to its graded algebra.
The filtered algebra of functions on a finite set of distinct points has a flat smoothing of its associated graded law.
Inside $F^n[t]$ take the algebra
\[
  \mathcal R=\sum_{j\ge 0}t^jV_j ,
\]
a direct graded sum as a vector space over $F$; it is the Rees algebra of the filtration.
It is finite free over $F[t]$ on the elements $t^{d_i}u_i$, where $u_i$ is a basis of $F^n$ adapted to the filtration, with $u_0=1$, and $d_i$ is the least degree $j$ with $u_i\in V_j$.
Its special fiber at $t=0$ is the associated graded algebra, and inverting $t$ gives the split algebra of functions over $F[t,t^{-1}]$.
This gives smoothability in the sense of the space of laws on a basis that begins with the unit.

The graded algebra of our $2s$ points has Hilbert function $(1,k,k,1)$, by Step 4.
Identify its last degree with $Fl$ by means of the weight functional of \eqref{eq:S07:moments}.
Its multiplication $X\times X\times X\to Fl$ then equals $\Phi$, by Step 3.
The resulting pairing between its first and second homogeneous degrees is nondegenerate: $\Phi(x,-,-)=0$ entails $\lambda_av_a(x)=0$ for every $a$ by independence of the quadratic arrays, hence $x=0$.
The second graded degree can therefore be identified with $X^*$, and the full law of the graded algebra is \eqref{eq:S07:law} with $Z=0$ and $D=0$.
Together with Step 1 this proves the generic smoothability claim for the first two pairs, $(3,0)$ and $(4,0)$.

\medskip\noindent
Step 6. One more point for $(k,\dim Z)=(3,1)$.
Now let $k=3$ and put
\[
  K_2=\ker\bigl(\Sym^2X\longrightarrow X^*,\ Q\longmapsto\Phi(Q,-)\bigr),
\]
which has dimension three.
For the preceding $8$ points, where $\Phi$ may be generic, every $Q\in K_2$ evaluates on those points to an affine linear polynomial $\ell_Q$.
This follows from their graded multiplication: the class of $Q$ in the second graded degree is $\Phi(Q,-)=0$.
The polynomial $\ell_Q$ is unique, since evaluation of polynomials of degree at most one is injective, and it depends linearly on $Q$.
Attach a ninth point $w$.
The extra quadratic functional, restricted to the old kernel $K_2$, is
\begin{equation}\label{eq:S07:psi}
  \Psi_w(Q)=Q(w)-\ell_Q(w)\qquad(Q\in K_2).
\end{equation}

For generic $\Phi$, the quadratic map $w\mapsto(Q\mapsto Q(w))$ from $X^*$ into $K_2^*$ is dominant.
To verify this without any assumption on the characteristic, use the chart on which the contractions of $\Phi$ with the three diagonal quadratic monomials are independent.
On it, solve the three linear constraints $\Phi(Q,-)=0$ to obtain a basis of $K_2$ parametrized by the monomials off the diagonal.
At the diagonal cubic this basis is $x_1x_2,x_1x_3,x_2x_3$.
In coordinates $(a,b,c)$ of $w$, their evaluation polynomials are $ab,ac,bc$.
These are algebraically independent in every characteristic, because their matrix of integer exponents is nonsingular over $\Q$, so that distinct powers give distinct monomials.
For each degree $j$, the coefficient matrix of the monomials of degree $j$ in the parametrized quadratic polynomials therefore has full column rank at the diagonal cubic, and some corresponding minor is nonzero in the generic function field.
It follows for all $j$ that the three generic quadratic polynomials are algebraically independent.
This proves the generic dominance.
It persists after extension of that function field, since the same matrices of monomial coefficients keep their rank.
Subtracting the affine linear corrections in \eqref{eq:S07:psi} does not destroy dominance: the top homogeneous part of an alleged algebraic relation would give a nonzero homogeneous relation among the quadratic parts.

Consequently the generic functional $E|_{K_2}$ is attained in \eqref{eq:S07:psi} after a field extension.
More explicitly, take the generic $E$ independent of the parameters of the cubic decomposition and of the construction of the points.
Its restriction to $K_2$ is generic, since restriction is a surjective linear map.
The dominant map \eqref{eq:S07:psi} reaches this generic point after extension to the function field of its generic fiber.
In particular the functional is nonzero, and so the new point $w$ differs from all the old points.

Adding the point $w$ increases the rank of the evaluation of polynomials of degree at most two by one: a polynomial $Q-\ell_Q$ vanishes at all the old points and has a nonzero value at the new point.
Thus the new dimensions of $V_0,V_1,V_2$ are $1,4,8$.
Extend the old weights by zero on the new point.
They still annihilate $V_2$ and give the nonzero cubic moment $\Phi$, whence $\dim V_3=9$.
The associated graded law is again smoothable, by Step 5, and it has Hilbert function $(1,3,4,1)$.

Restricting functions to the original points gives a map of associated graded algebras onto the previous algebra.
Its kernel in degree two is a one-dimensional space $Fz$, represented by the coordinate vector of the new point, which belongs to $V_2$ by \eqref{eq:S07:psi}.
This kernel is annihilated by the first degree, because the map in degree three is an isomorphism, as the old weights detect.
Choose any lifts to the new degree two of a basis of $X^*$, the degree two of the previous algebra.
Then the extra coordinate $E'$ of the multiplication, its component along $z$, restricts on $K_2$ to $\Psi_w$.
Because $E|_{K_2}=\Psi_w$, the difference $E-E'$ vanishes on $K_2$, so it is a linear functional that factors through the quadratic map $Q\mapsto\Phi(Q,-)$ into $X^*$.
Changing the lifts of the basis of $X^*$ by multiples of $z$ absorbs such a difference.
Hence the new graded law is isomorphic to the law \eqref{eq:S07:law} for the generic $\Phi$ and $E$, with $D=0$.

\medskip\noindent
The generic smoothings, together with the changes of generators that remove $D$ and the closedness argument at the beginning, prove all three assertions.
All operations used ordinary symmetric multilinear coordinates and are valid in characteristics two and three.
\end{proof}

We can now prove the theorem.
The first two steps repeat the reductions of \cref{src:14.9:thm2}.
The new work is the normal form of the law over a valuation ring, in Steps 3 and 4.
It has to be reached without inverting any element of the valuation ring, because the rank of the pairing may drop over the residue field.
For this reason the divisions are carried out only in a universal family, over a ring $P$ in which the relevant parameters are units, and the bound is brought back to the universal family over a polynomial ring $U$ by purity before the given algebra is substituted.

\begin{proof}[Proof of \cref{src:14.10:thm1}]
Step 1. Reduction to an augmented algebra over a valuation ring.
Use the faithfully flat extension $A\to C$ and the augmentation of $C\otimes_AC$ given by the multiplication map, and then the maximum over valuation rings of \cref{sec:src:14.1} for tensors over $C$.
As in the proof of \cref{src:14.9:thm2}, this reduces the theorem to finite free augmented algebras over each valuation domain $O$ attached to a bounded seminorm of $C$, with fraction field $K$ and free augmentation kernel $J$.
The hypothesis applies to the generic algebra after passage to an algebraic closure of $K$, and there the kernel of the augmentation is the radical.
If the generic algebra is of class (i), then $J_K^3=0$ and $\dim J_K^2\le 2$, and Steps 4 and 5 of the proof of \cref{src:14.9:thm2} show that the algebra has rate $r$ over $O$.
Otherwise the generic algebra is of class (ii), and then
\[
  J_K^4=0,\qquad\dim J_K^3=1,\qquad\dim J_K^2=h+1 .
\]

\medskip\noindent
Step 2. A decomposition over $O$.
Finite Smith reduction of the matrices of the product map and of the triple product map, as in Step 4 of the proof of \cref{src:14.9:thm2}, gives nested saturated free direct summands
\[
  J\cap J_K^3=Ol\subset J\cap J_K^2=W\oplus Ol\subset J,
\]
where $W$ has rank $h$.
Here we use that $Ol$, a direct summand of $J$ contained in $J\cap J_K^2$, is also a direct summand of $J\cap J_K^2$.
Choose a free complement $V$ of $W\oplus Ol$ in $J$; it has rank $e$.
So the algebra decomposes as
\[
  O\cdot 1\oplus V\oplus W\oplus Ol .
\]
Since the modules are torsion-free, the relations between the powers of $J_K$ give
\[
  VV\subset W\oplus Ol,\qquad VW\subset Ol,\qquad W^2=0,\qquad Jl=0 .
\]

\medskip\noindent
Step 3. The pairing and the associativity condition.
The product of $V$ and $W$ takes values in $Ol$; write it as a bilinear form $C_0:V\times W\to O$.
Over $K$ it is the pairing of the theorem, so it has rank $k$ over $K$.
Here $1\le k\le h$ and $h-k\le 1$.
Write $B_0$ for the residual product on $V$ with values in $W$, that is, the component in $W$ of the product of two elements of $V$.
The remaining associativity condition is the symmetry of
\[
  C_0\bigl(v,B_0(v',v'')\bigr)
\]
in its three variables $v,v',v''\in V$.
Indeed the part of the product of two vectors of $V$ that lies in $Ol$ annihilates the radical, so the product of $v$ with $v'v''$ is $C_0(v,B_0(v',v''))l$, and every product of three elements of $J$ of which one lies in $W\oplus Ol$ is zero.

\medskip\noindent
Step 4. A normal form with polynomial parameters.
Use finite Smith reduction of $C_0$ to choose bases $x_1,\dots,x_k$ and $y_j$ of $V$, and $u_1,\dots,u_k$ and possibly $z$ of $W$, such that
\[
  C_0(x_i,u_j)=\delta_{ij}c_i,\qquad c_i\ne 0,\qquad c_i\mid c_{i+1}\ \text{in }O,
\]
with all other entries zero.
The vector $z$ is present when $h=k+1$, and there are $e-k$ vectors $y_j$.
Let $q_i$ be the ratios, so that $c_{i+1}=c_iq_i$.
We call the indices $1,\dots,k$ of the $x_i$ and the $u_i$ active.

The active components of $B_0(y_j,v)$, those along the $u_i$, vanish for every $v\in V$.
Triple symmetry gives $C_0(x_i,B_0(y_j,v))=C_0(y_j,B_0(x_i,v))=0$, because $C_0(y_j,-)=0$.
The left side is $c_i$ times the component of $B_0(y_j,v)$ along $u_i$, and $c_i$ is a nonzero element of the domain $O$.

The remaining active coefficients, those of the products $x_ix_j$ along the $u_b$, have the following polynomial parametrization, which requires no inversion in $O$.
For each multiset $I$ of three active indices, choose its largest index $a$, and introduce the coefficient along $u_a$ of the product of the other two generators as a parameter $s_I$.
For each index $b$ in this multiset, triple symmetry forces the coefficient along $u_b$ of the product of the other two generators to be
\[
  (c_a/c_b)\,s_I,\qquad c_a/c_b=q_bq_{b+1}\cdots q_{a-1},
\]
the ratio being the indicated product of the $q_i$.
These identities follow by cancelling the nonzero $c_b$ in the valuation domain: by triple symmetry, $c_b$ times the coefficient in question equals $c_as_I$.
Conversely, coefficients defined in this way satisfy triple symmetry identically in the polynomial parameters $s_I,c_1,q_i$.
The component along $z$ of the products of $V$ with $V$, when $z$ is present, and their component along $l$ are arbitrary symmetric forms on $V$, with no further constraints.

Thus the entire structural law of our algebra over $O$ is a specialization of a universal law over a polynomial ring $U$ over $\Z$, in just these independent parameters: $c_1$, the $q_i$, the $s_I$, and the coefficients of the one or two symmetric forms.
The universal law is associative by the same check of triple symmetry.

\medskip\noindent
Step 5. A pure parameter extension.
Pass to a parameter extension $U\subset P$, pure as an extension of abelian groups, in which all the formal $c_i$ are inverted and the forms on the block of the $y_j$ with values in $Ol$, and in $Oz$ when $z$ is present, are diagonalized simultaneously.
In the case of two forms, also invert the determinant of the form on the block of the $y_j$ with values in $Oz$.
For clarity, we use the same parameter ring as in the proof of \cref{src:14.9:thm1} for the forms on this block, with all the parameters that do not belong to the block kept independent.
In it we invert the formal $c_1$ and $q_i$ and, in the case of two forms, the diagonal entries of the first form, the one with values in $Oz$.

The image of the corresponding map of parameters contains a dense open subset of the affine space of the parameters of $U$ over every algebraically closed field, in every characteristic.
The generic single form or pair of forms can be diagonalized, with the chosen first form nondegenerate, and the independent parameters $c_1,q_i$ are free to be nonzero.
Hence the map out of $U$ is injective and remains so modulo every prime number.
The rings are torsion-free, and the Smith normal form together with divisibility by prime powers gives purity, as in \cref{src:14.8:lem1}.
When the block of the $y_j$ is empty, omit the parameters of the forms and only invert the $c_i$ universally; the same argument gives purity.
We do not assert that the elements $c_i$ of our algebra, or the determinant above, are units in $O$.
The bound for the rate will be descended to the universal law before we specialize.

\medskip\noindent
Step 6. Separating the block of the $y_j$.
Work in the extension $P$, and change the basis of the block of the $y_j$ so that the forms on it are diagonal.
When $z$ is present, use the nondegenerate form with values in $z$ on this block to shift each $x_i$ by a suitable linear combination of the $y_j$, so that all products $x_iy_j$ have zero component along $z$.
This preserves $C_0$ and the active quadratic coefficients, because the old vectors $y_j$ annihilate $W$ and their products with $V$ have no active component along the $u_i$.
In both cases eliminate the remaining components along $l$ of the products $x_iy_j$ by subtracting appropriate multiples of the $u_i$ from each $y_j$.
This is possible because the $c_i$ are units here.
It leaves the products of the $y_j$ with each other unchanged, since the $y_j$ annihilate $W$ and $W^2=0$.
The vectors $y_j$ now annihilate every radical basis vector outside their block, their products with each other inside the block are mutually orthogonal, and each square $y_j^2$ lies in the span of $l$ and possibly $z$, which annihilates the radical.

\medskip\noindent
Step 7. Deformation and splitting.
Apply the same deformation as in the proof of \cref{src:14.9:thm1},
\[
  y_j^2\longmapsto y_j^2+ty_j ,
\]
leaving all other products unchanged.
Associativity holds: products of the other radical vectors have no component along the $y_j$, the values of the squares annihilate the radical, and the displayed diagonal relations suffice to check every triple of radical basis vectors.
On inverting $t$, the idempotents $y_j/t+w_j/t^2$, where $w_j$ is the value of $y_j^2$ before the deformation, split off $e-k$ ideals that are free of rank one.
The complementary free algebra has length
\[
  1+k+h+1=k+h+2 ,
\]
with basis its new unit together with the $x_i$, the $u_i$, possibly $z$, and $l$.
These radical vectors all annihilate the split idempotents.
The structure constants of the complementary algebra satisfy \eqref{eq:S07:law} after the pairing is normalized by the invertible $c_i$, that is, after $u_i$ is replaced by $u_i/c_i$.

The length of the complementary algebra is at most ten.
If it is at most seven, \cref{src:4.3} applies directly, because its hypothesis on the fibers is automatic in that range.
The remaining possibilities are $k=h=3$, $k=3$ with $h=4$, and $k=h=4$, of lengths eight, nine and ten.
These are the three small model families of \cref{src:14.10:lem1}, with $(k,\dim Z)$ equal to $(3,0)$, $(3,1)$ and $(4,0)$, and their geometric prime fibers are smoothable by that lemma.
So \cref{src:4.3} applies to their finite free complementary algebras, including all specializations of the parameters of the models, and gives the optimal rate $k+h+2$.

\medskip\noindent
Step 8. Descent.
Thus the rate of the multiplication tensor of the deformed law over the Laurent parameter ring $P[t,t^{-1}]$ is at most the sum of the rates of the split factors of rank one and the length of the complementary algebra, that is, $(e-k)+(k+h+2)=r$.
Laurent specialization at $t=0$, \cref{src:14.9:lem1}, bounds the rate of the undeformed universal law in the extension $P$, and pure descent for abelian groups, \cref{src:2.5}, bounds the rate of the universal law over $U$.
Specialization now gives the bound for our algebra over $O$, without any inversion in that algebra.
This works over each valuation domain attached to a bounded seminorm of $C$.
The maximum over valuation rings and the faithfully flat descent of Step 1 give the upper bound over $A$.
The flattening at the unit, \eqref{eq:src:4.1}, gives equality.
\end{proof}

\section{Large radical filtrations and smoothability bands}\label{sec:src:15}

The results of \cref{sec:src:4} and of \cref{sec:src:14.8,sec:src:14.9,sec:src:14.10} give the optimal asymptotic rank of multiplication for finite free algebras whose fibers are small in some respect.
Either the length is at most ten, or the fibers are complete intersections, or the radical of each fiber has a square or a cube of small dimension.
Small length is far from necessary.
In this section the radical of the fibers is large, and the length has no bound.

We recall how the size of a local algebra is measured.
Let $B$ be a finite local algebra over an algebraically closed field, with maximal ideal $\mathfrak m$.
The ideals $B\supseteq\mathfrak m\supseteq\mathfrak m^2\supseteq\cdots$ form the radical filtration of $B$, and the quotients $\mathfrak m^i/\mathfrak m^{i+1}$ are its layers.
The Hilbert function of $B$ is the list of the dimensions of the layers.
We say that $B$ has type $(1,e,h,g)$ if the layers have dimensions $1$, $e$, $h$, $g$ and $\mathfrak m^4=0$, and that it has type $(1,e,h)$ if they have dimensions $1$, $e$, $h$ and $\mathfrak m^3=0$.
The number $e=\dim\mathfrak m/\mathfrak m^2$ is the embedding dimension, the least number of generators of $B$ as an algebra.
The sum of the entries of the type is the length of $B$.
The second layer is spanned by the products of two generators and the third layer by the products of three.
So $h$ is at most the number $\binom{e+1}{2}$ of monomials of degree two in $e$ variables, and $g$ is at most the number $\binom{e+2}{3}$ of monomials of degree three.
We call a type full-square if $h=\binom{e+1}{2}$.
This means that the products of two generators are linearly independent modulo $\mathfrak m^3$, so that the generators satisfy no quadratic relation.

For a fixed embedding dimension $e$, each theorem below holds for all values of $h$, or of $g$, in certain intervals.
We call such an interval a band.
A type is called universally smoothable over an algebraically closed field if every local algebra of this type over the field is smoothable in the sense of \cref{sec:src:4.1}, that is, if its multiplication law is a limit of laws of split algebras.

\Cref{src:15.1} treats radicals with cube zero, of type $(1,e,h)$ with $h$ close to its largest value.
\Cref{src:15.2,src:15.3,src:15.4} treat types $(1,e,h,g)$ with a top layer of dimension one, of dimension two or three, and of dimension close to the largest possible.
The main result is \cref{src:15.5}, a phase diagram for the full-square types $(1,e,\binom{e+1}{2},g)$ with $e\ge5$.
These types are universally smoothable when $g\le3$ and when $g\ge\binom{e+2}{3}-e-3$, and for no other value of $g$.
The statement holds in characteristic zero, in every characteristic up to $89$, and in every characteristic outside a fixed finite set of primes, which we do not determine.
For $g$ in the two bands, the multiplication tensors of the corresponding laws have optimal asymptotic rank over the base rings specified in the theorem.
For $g$ between the bands, the generic algebra of the type is not smoothable, and its multiplication tensor has border rank larger than its length.

Three properties of an algebra occur in these statements: smoothability over a field, the asymptotic rank of multiplication over a general base ring, and the border rank of multiplication over a field.
They are different properties and we keep them apart.
As explained in \cref{sec:src:4}, smoothability of all geometric fibers does not by itself give the asymptotic rank over a ring.
In the opposite direction, an algebra that is not smoothable, even one whose multiplication tensor has border rank larger than the length, is not thereby shown to have asymptotic rank larger than the length.
The obstruction in the middle of the phase diagram is of this kind.
It concerns border rank at exponent one, and it leaves the asymptotic rank of those algebras open.

The proofs follow the pattern of \cref{sec:src:14.9}.
A universal family of laws is exhibited as a limit of function algebras of finite sets of points.
This is done over an extension of the coefficient ring that is pure, or at least additively pure.
The Laurent specialization lemma of \cref{sec:src:14.9} and the descent results of \cref{src:2.4,src:2.5} then return the bound on the asymptotic rank.
From one band to the next the configuration of points changes, and so does the proof that the configurations reach the generic law in every characteristic.
This second part consists of explicit configurations, of differential arguments that are valid in every characteristic, and of exact determinant computations.
It is long, and it is carried out in \cref{sec:app:PA,sec:app:PB,sec:app:PC,sec:app:PD,sec:app:PE}.
In this section we state the results, describe the constructions, and give in full the arguments that are short.

\subsection{Structural laws and conventions}\label{sec:src:15.1}

Over a field, the theorems below are about local algebras of a given type.
Over a ring $A$ there is no such type, because the layers of the fibers can change from one prime of $A$ to the next.
We therefore work with an algebra that is split into free modules which multiply the way the layers of a local algebra do, and we do not ask that these modules be the layers of the fibers.
The valuative results of \cref{sec:src:14.1} reduce several questions over a general base ring to explicit families of local laws of this form.
An instance is the proof in \cref{sec:src:14.10}, where the free modules were saturated lattices over a valuation ring.

For $e\ge1$ put
\[
D_e=\binom{e+1}{2},\qquad C_e=\binom{e+2}{3}.
\]

\begin{definition}\label{src:15.1:def1}
Let $A$ be a nonzero commutative ring.
A structural law of type $(1,e,h,g)$ over $A$ is a commutative associative unital finite free $A$-algebra equipped with a decomposition
\[
A1\oplus V\oplus W\oplus L
\]
into free submodules of ranks $1$, $e$, $h$, $g$ that satisfies
\[
VV\subseteq W\oplus L,\qquad VW\subseteq L,\qquad W^2=0,\qquad L(V\oplus W\oplus L)=0 .
\]
\end{definition}

We call $V$, $W$ and $L$ the first layer, the quadratic layer and the top layer of the law, and when $g$ is $1$, $2$ or $3$ we say that the law has one, two or three top directions.
A structural law over a field is called a field law.
In particular we do not require that $V$, $W$, $L$ be the radical layers after specialization.
For instance, let $p$ be a prime number and give the free module $\Z1\oplus\Z x\oplus\Z w\oplus\Z\ell$ the products $x^2=pw$ and $xw=\ell$, all other products of $x$, $w$, $\ell$ being zero.
This is a structural law of type $(1,1,1,1)$ over $\Z$.
Over $\Q$ it is the algebra $\Q[x]/(x^4)$, a local algebra of type $(1,1,1,1)$.
Over $\F_p$ we get $x^2=0$, the square of the radical is spanned by $\ell$, and the local algebra has type $(1,2,1)$.

We use the following notation for a structural law.
Put $c=D_e-h$.
The product of two elements of $V$ has a component in $W$ and a component in $L$.
The first component defines a linear map
\[
\beta\colon\Sym^2V\to W,
\]
the graded quadratic product.
Here $\Sym^2V$ is the symmetric square of $V$; if $x_1,\dots,x_e$ is a basis of $V$, the monomials $x_ix_j$ with $i\le j$ form a basis of it.
The second component is an arbitrary symmetric bilinear map $V\times V\to L$, and we call its values the top corrections of $VV$.
The product $V\times W\to L$ defines a linear map
\[
\mu\colon W\to\Hom(V,L),
\]
the pairing.
We say that the law has onto quadratic product if $\beta$ is surjective.

For $x,y,z\in V$ we have $(xy)z=\mu(\beta(xy))(z)$, because $z$ annihilates the component of $xy$ in $L$.
By associativity and commutativity the trilinear map
\[
V\times V\times V\to L,\qquad (x,y,z)\mapsto\mu(\beta(xy))(z),
\]
is symmetric.
We call it the cubic array of the law and denote it by $\mu\beta$.
It is a linear map from the module $\Sym^3V$ of cubic forms to $L$, and we refer to it also as the cubic map.
Every other product of three elements of $V\oplus W\oplus L$ is zero, whichever way it is bracketed.
Hence the symmetry of $\mu\beta$ is the only condition that associativity imposes.
Any $\beta$, any $\mu$ for which $\mu\beta$ is symmetric, and any top corrections define a structural law.

\begin{definition}\label{src:15.1:def2}
Consider a structural law for which $\beta$ is onto and $c\ge0$.
Then $\ker\beta$ is a direct summand of $\Sym^2V$ of rank $c$; its elements are the quadratic relations of the law.
The law satisfies the condition of independent consequences if the multiplication map
\[
V\otimes_A\ker\beta\longrightarrow\Sym^3V
\]
remains injective after base change to every residue field of $A$.
Equivalently, in every residue field of $A$ the $ce$ multiples of degree three of the quadratic relations are linearly independent.
\end{definition}

The cubic forms in this definition are polynomials in the usual sense.
The module $\Sym^3V$ has the monomials of degree three as a basis, and no divided powers are involved.
When $c=0$ an onto map $\beta$ is an isomorphism and the condition holds automatically.
The condition is natural because the cubic array vanishes on every product $xq$ with $x\in V$ and $q\in\ker\beta$.
Under the condition these products span, in each fiber, a space of dimension $ce$, and the cubic array factors through a quotient of the cubic forms of dimension $C_e-ce$.

We fix the meaning of the conclusions.
Let $C$ be a finite free $A$-algebra of rank $n$, and let $M_C^{(m)}$ be its multiplication tensor of order $m$, as in \cref{sec:src:4.1}.
We call $n$ the length of $C$.
We say that $C$ has optimal multiplication rate over $A$ if
\[
\tR_A\bigl(M_C^{(m)}\bigr)=n\qquad\text{for every fixed }m\ge3,
\]
that is, for every fixed number of inputs at least two.
All statements about rank over a ring in this section are of this form.
The lower bound is always the unit flattening bound \eqref{eq:src:4.1}, and the upper bound is obtained by pure descent.

An algebra over a field is called geometrically smoothable if it becomes smoothable over an algebraic closure of the field.
When a theorem asserts that the field laws of some type are smoothable, or makes a hypothesis on the geometric fibers of an algebra, the type in question is the radical Hilbert function of a local algebra, as defined at the beginning of the section.
It is not the type of a structural decomposition.

\subsection{Radicals with cube zero}\label{sec:src:15.2}

We begin with algebras that have no top layer.
These are the algebras $C=A1\oplus V\oplus W$ with $VV\subseteq W$ and $(V\oplus W)W=0$, in which the product of any three elements of $V\oplus W$ is zero.
Such a law is given by its quadratic product alone, that is, by $h$ symmetric bilinear forms on $V$, and any $h$ forms define a law.
In \cref{sec:src:14.9} the optimal rate was proved for $h\le2$.
The next theorem adds the opposite end of the range, where $h\ge\binom e2-2$.
Since $D_e-\binom e2=e$, this is the range in which the law has at most $e+2$ quadratic relations.
The theorem also adds a few isolated cases.

\begin{theorem}\label{src:15.1}
Let $A$ be a nonzero commutative ring.
Suppose a finite free structural algebra over $A$ has layers $(1,e,h)$, that is, a free decomposition $A1\oplus V\oplus W$ with $V$ of rank $e$ and $W$ of rank $h$, such that
\[
VV\subseteq W,\qquad (V\oplus W)W=0,\qquad 0\le h\le D_e .
\]
Suppose that one of the following holds:
\begin{enumerate}[label=(\alph*)]
\item $h\le2$;
\item $\displaystyle h\ge\binom{e}{2}-2$;
\item $(e,h)$ is one of the additional certified pairs $(4,4)$, $(5,4)$, $(5,6)$, $(5,7)$, $(5,8)$, $(6,13)$.
\end{enumerate}
Then the following hold.
\begin{enumerate}[label=(\roman*)]
\item The asymptotic multiplication rank of the algebra is $1+e+h$, over every nonzero commutative ring $A$.
\item The associated field laws are geometrically smoothable.
\item The conclusion (i) also holds for every finite free algebra over a nonzero commutative ring whose geometric prime fibers are local algebras with radical of cube zero of these types; the type may vary from fiber to fiber.
\end{enumerate}
\end{theorem}

The range (b) is a theorem for every embedding dimension $e$, proved by one argument for all $e$, with the single exception of the pair $(5,8)$, which is certified together with the pairs of (c).
Apart from that pair it is not a finite verification.
The pairs in (c) are verified one at a time.

The idea of the proof is that of \cref{sec:src:14.9}, with a different way of reaching the generic law.
We take $n=1+e+h$ points in affine space of dimension $e$.
Their algebra of functions is split.
When the points move together to one point, this algebra degenerates to a local algebra with radical of cube zero and type $(1,e,h)$.
The $h$ quadratic forms of the limit are explicit functions of the points.
The task is to show that every sufficiently general $h$-tuple of forms arises in this way, and that this is so in every characteristic.

\begin{proof}[Outline of the proof]
For $h\le2$, assertion (i) is the theorem on two symmetric forms in \cref{sec:src:14.9} and assertion (iii) is the theorem on local fibers proved there.
Assertion (ii) follows from the deformation used in their proofs: it exhibits the generic law as a limit of products of copies of the field and an algebra of length at most three, and algebras of length at most seven are smoothable by \cref{src:4.3}.
Assume from now on that $(e,h)$ is as in (b) or (c), and put $n=1+e+h$.

Step 1 (the universal law).
Fix bases $x_1,\dots,x_e$ of $V$ and $y_1,\dots,y_h$ of $W$.
A law as in the theorem is given by the coefficients in
\[
x_ix_j=\sum_{s=1}^{h}\beta^s_{ij}\,y_s,\qquad \beta^s_{ij}=\beta^s_{ji},
\]
and these coefficients are arbitrary, because all products of three radical elements vanish.
Let $U$ be the polynomial ring over $\Z$ in the variables $\beta^s_{ij}$ with $i\le j$.
Every law of the theorem, over every ring $A$, is a base change of the universal law over $U$.
It therefore suffices to show that the universal law has multiplication rate at most $n$ over $U$.

Step 2 (points).
Let $P_0$ be the polynomial ring over $\Z$ in variables $w^{(s)}_i$ with $1\le s\le h$ and $1\le i\le e$.
Consider the following $n$ points of affine space of dimension $e$ over $P_0$: the origin, the $e$ coordinate points, and the $h$ points $w^{(s)}=(w^{(s)}_1,\dots,w^{(s)}_e)$.
Their algebra of functions is $P_0^n$ with coordinatewise operations.
Let $x_i\in P_0^n$ be the $i$th coordinate function and let $\chi_s\in P_0^n$ be the function that is one at $w^{(s)}$ and zero at the other points.
The elements $1,x_1,\dots,x_e,\chi_1,\dots,\chi_h$ form a basis of $P_0^n$, since they are obtained from the basis of indicator functions of the $n$ points by a triangular matrix with ones on the diagonal.
Comparing values at the $n$ points one finds
\[
x_ix_j=\delta_{ij}x_i+\sum_{s=1}^{h}\beta^s_{ij}(w)\,\chi_s,\qquad
x_i\chi_s=w^{(s)}_i\chi_s,\qquad
\chi_s\chi_{s'}=\delta_{ss'}\chi_s,
\]
where
\[
\beta^s_{ij}(w)=w^{(s)}_iw^{(s)}_j\quad(i\ne j),\qquad \beta^s_{ii}(w)=\bigl(w^{(s)}_i\bigr)^2-w^{(s)}_i .
\]
The coefficient $\beta^s_{ij}(w)$ is a difference of evaluations: it is the value of $x_ix_j$ at the point $w^{(s)}$ minus the value there of the affine function that agrees with $x_ix_j$ at the origin and at the coordinate points.

Step 3 (degeneration).
In $P_0[t]^n$ put $X_i=tx_i$ and $Y_s=t^2\chi_s$, so that the first layer is scaled by $t$ and the second by $t^2$.
The formulas of Step 2 give
\[
X_iX_j=t\,\delta_{ij}X_i+\sum_{s=1}^{h}\beta^s_{ij}(w)\,Y_s,\qquad
X_iY_s=t\,w^{(s)}_iY_s,\qquad
Y_sY_{s'}=t^2\delta_{ss'}Y_s .
\]
So the $P_0[t]$-module spanned by $1$, the $X_i$ and the $Y_s$ is a $P_0[t]$-algebra, free on these elements.
After inverting $t$ it is all of $P_0[t,t^{-1}]^n$, a split algebra, whose multiplication tensors have rank $n$.
At $t=0$ it is the law of the theorem with quadratic coefficients $\beta^s_{ij}(w)$.
By the Laurent specialization lemma of \cref{sec:src:14.9}, the law with coefficients $\beta^s_{ij}(w)$ has multiplication rate at most $n$ over $P_0$.

Step 4 (the parametrization).
The arrays $\beta^s_{ij}(w)$ are varied by invertible linear maps on $V$ and on $W$.
Let $P$ be obtained from $P_0$ by adjoining the entries of a square matrix $a$ of size $e$ and of a square matrix $a'$ of size $h$, and the inverses of their determinants.
Define a ring homomorphism $U\to P$ by
\[
\beta^s_{ij}\longmapsto\sum_{s'=1}^{h}a'_{ss'}\sum_{k,l=1}^{e}a_{ki}\,a_{lj}\,\beta^{s'}_{kl}(w).
\]
The law over $P$ obtained from the universal law along this homomorphism is isomorphic to the law of Step 3 at $t=0$, after base change to $P$ and a change of the bases of $V$ and $W$ by $a$ and $a'$.
Its multiplication rate over $P$ is therefore at most $n$.

Step 5 (purity and descent).
By \cref{app:PA:differential}, for $(e,h)$ as in (b) or (c) and over every algebraically closed field, the differential of the map from the parameters $(w,a,a')$ to the coefficient arrays is onto at some point.
A morphism to an affine space whose differential is onto at a point of a smooth variety is dominant, in any characteristic.
Hence the homomorphism $U\otimes F\to P\otimes F$ is injective for $F=\Q$ and for $F=\F_p$ with $p$ any prime.
Both rings are torsionfree.
As in the proof of \cref{src:4.4}, it follows that $U\to P$ is injective and additively pure: divisibility by a prime descends from $P$ to $U$, then divisibility by prime powers, and integer Smith form gives the descent of integer linear systems.
\Cref{src:2.5} now gives multiplication rate at most $n$ over $U$.
With the lower bound \eqref{eq:src:4.1} this proves (i).

Step 6 (the differential).
For the range (b), \cref{app:PA:band} proves the surjectivity of the differential for all $e$ at once, except at the pair $(5,8)$, which is certified with the pairs of (c).
It groups the coordinates in pairs, with one block of three coordinates when $e$ is odd.
Local variations of the points remove the diagonal entries of the forms, and this is done without dividing by two, so that characteristic two is included.
The argument, with the exact determinants for the small configurations on which it rests, is given in full in \cref{sec:app:PA}.
The pairs in (c) are certified in \cref{app:PA:pairs}.

Step 7 (smoothability).
Over an algebraically closed field the parametrization of Step 4 is dominant, by Step 5.
A law in its image is isomorphic to the fiber at $t=0$ of the family of Step 3, whose fibers at $t\ne0$ are split, so it is smoothable.
The smoothable laws form a closed subset of the space of laws, and the laws of the theorem with given $(e,h)$ form an affine space.
Hence all of them are smoothable, which is (ii).

Step 8 (local geometric fibers).
For (iii) one argues as in the theorem on local fibers in \cref{sec:src:14.9}.
Let $C$ be a finite free $A$-algebra whose geometric prime fibers are as in (iii).
After the faithfully flat base change $A\to C$ the algebra has an augmentation, and by the local-to-global formula for valuation rings in \cref{sec:src:14.1} it suffices to treat $D=C\otimes_A\mathcal O$ for each valuation ring $\mathcal O$ attached to a bounded seminorm of $C$.
Let $K$ be the fraction field of $\mathcal O$ and $J$ the augmentation ideal of $D$.
Over an algebraic closure of $K$ the algebra is local with radical of cube zero and of some type $(1,e,h)$ as in the theorem, so $J_K^3=0$ and $\dim J_K^2=h$.
The saturated lattice $W=J\cap J_K^2$, spanned over $K$ by the second power of the generic radical, is a free direct summand of $J$ of rank $h$, by Smith reduction over the valuation ring with finitely many pivots, and it annihilates $J$.
With a free complement $V$ we obtain $D=\mathcal O1\oplus V\oplus W$ with $VV\subseteq W$ and $(V\oplus W)W=0$.
The rank of the product $V\times V\to W$ may drop over the residue field of $\mathcal O$ by any amount.
This is permitted, because part (i) puts no condition on the quadratic product.
Part (i) applies to $D$, and the local-to-global formula together with pure descent, \cref{src:2.4}, gives the bound over $A$.
\end{proof}

\subsection{One top direction}\label{loc:S08:one-top}

We now add a top layer of rank one.
The type is $(1,e,h,1)$; we write $L=A\ell$ and $h=D_e-c$, so that $c$ is the number of quadratic relations.
In \cref{sec:src:14.10} the second layer was small, with $h\le4$.
Here it is large, and the main range is $c\le\lfloor 2e/3\rfloor$.

Over a general base ring the theorem needs some control of the quadratic product or of the pairing $V\times W\to L$.
One sufficient hypothesis is that $\beta$ is onto with independent consequences, as in \cref{src:15.1:def2}.
The other is that the pairing is in the following normal form.
It is the form produced by Smith reduction in the proof in \cref{sec:src:14.10}, in the case where the pivots are units.

\begin{definition}\label{src:15.2:def1}
Let $g=1$.
A structural law of type $(1,e,h,1)$ with $L=A\ell$ has a normalized pairing of active rank $k$, where $k\le\min(e,h)$, if there are bases $x_1,\dots,x_e$ of $V$ and $u_1,\dots,u_h$ of $W$ such that
\[
x_iu_j=\delta_{ij}\,\ell\quad\text{for }i,j\le k,
\qquad
x_iu_j=0\quad\text{if }i>k\text{ or }j>k .
\]
The basis vectors $x_i$ and $u_j$ with $i,j\le k$ are called active, and the others inactive.
We call such a law normalized, and we say that the pairing has full active rank if $k=\min(e,h)$.
\end{definition}

In a normalized law write $x_ax_b=\sum_j\beta^j_{ab}u_j+\tau_{ab}\ell$.
Then $(x_ax_b)x_c=\beta^c_{ab}\ell$ if $c\le k$, and $(x_ax_b)x_c=0$ if $c>k$.
Associativity therefore says two things.
The coefficients $\beta^c_{ab}$ with $a,b,c\le k$ are symmetric in the three indices, and $\beta^c_{ab}=0$ when $c\le k$ and one of $a$, $b$ is larger than $k$.
Apart from this the law is free.
The active part of $VV$ is an arbitrary symmetric cubic array in the active variables of the first layer, and the components of $VV$ along the inactive $u_j$ and the top corrections are arbitrary.
In particular the quadratic product of a normalized law need not be onto.

The next theorem gives the optimal rate up to $c=\lfloor2e/3\rfloor$, and one step further when $e$ is not divisible by three.
Its last part shows that this range cannot be extended by much when $e$ is large.

\begin{theorem}\label{src:15.2}
Consider structural laws with one top direction, of type $(1,e,D_e-c,1)$.
\begin{enumerate}[label=(\roman*)]
\item For every embedding dimension $e$, the normalized laws of type $(1,e,D_e-c,1)$ with any permitted active pairing rank and
\[
0\le c\le\lfloor 2e/3\rfloor
\]
have multiplication rate $e+D_e-c+2$ over every nonzero commutative base ring.
\item The same holds at $c=\lfloor 2e/3\rfloor+1$ if $e\equiv1,2\pmod 3$, with the small valid dimensions included.
\item The structural version with onto quadratic product and independent consequences does not need a normalized pairing.
\item Every local algebra over a field with one of these Hilbert types is geometrically smoothable.
\item There are further finitely many pairs $(e,c)$ for which these conclusions hold in all characteristics, listed in \cref{tab:S08:one-top-pairs}, and monotone implications between different values of $c$, described after \cref{src:15.2:lem1}.
\item For $e\ge37$, by contrast, at every $c$ with
\[
\lfloor 2e/3\rfloor+3\le c\le e
\]
the generic field law of type $(1,e,D_e-c,1)$ with full active pairing rank is nonsmoothable, and the border rank of its multiplication tensor over an algebraic closure is greater than its length.
\end{enumerate}
\end{theorem}

\begin{proof}[Outline of the proof of the positive statements]
The method is again interpolation at points, and the points are now taken on a product of smooth affine curves.
The coordinates are grouped into blocks of two or three.
A block of two coordinates $(x,z)$ carries the curve $xz=1$.
A block of three coordinates $(x,z,w)$ carries the curve given by $xz=1$ and $wz=x^2+x$.
A block of two thus contributes one quadratic equation and a block of three contributes two.
A product of such curves in $e$ coordinates therefore satisfies at most $\lfloor2e/3\rfloor$ quadratic equations of this kind, which matches the range of $c$ in (i).
The points lie on three grids of different shapes.
The grids separate the values of cubics and of their first derivatives.
The number of points is at most the number of moment conditions of order at most two, and for three blocks of three coordinates the local equations are exactly as many as the unknowns.
For certain exceptional values of $c$ more directions are needed.
They are obtained by keeping the leading homogeneous parts of the relations fixed and varying the coefficients of their affine lower terms.

\Cref{sec:app:PB} carries this out.
\Cref{app:PB1:band} proves the band (i), \cref{app:PB1:structural} the structural version (iii) and \cref{app:PB1:smoothable} the smoothability (iv).
\Cref{app:PB2:rows} proves the rows (ii), for $e$ in the two nonzero residue classes modulo three, with curves that are graphs in four or five coordinates.
\Cref{app:PB2:pairs} establishes, by exact computation, the additional pairs of \cref{tab:S08:one-top-pairs}, which hold in every characteristic.
The negative statement (vi) is proved in \cref{app:PB3:negative}.
\end{proof}

\begin{table}[ht]
\centering
\caption{Additional pairs $(e,c)$, beyond the ranges (i) and (ii) of \cref{src:15.2}, at which the positive conclusions of the theorem hold in every characteristic. The middle row gives, for comparison, the largest $c$ covered by (i) and (ii).}\label{tab:S08:one-top-pairs}
\begin{tabular}{@{}lcccccccccccc@{}}
\toprule
$e$ & $5$ & $6$ & $7$ & $8$ & $9$ & $10$ & $11$ & $12$ & $13$ & $14$ & $15$ & $16$\\
\midrule
largest $c$ in (i), (ii) & $4$ & $4$ & $5$ & $6$ & $6$ & $7$ & $8$ & $8$ & $9$ & $10$ & $10$ & $11$\\
additional $c$ & $5$ & $5,6$ & $6,7$ & $7$ & $7,8$ & $8$ & $9$ & $9,10$ & $10$ & $11$ & $11,12$ & $12$\\
\bottomrule
\end{tabular}
\end{table}

\Cref{tab:S08:one-top-pairs} contains seventeen pairs $(e,c)$.
Some of these cases are also obtained independently by another proof.

The results of \cref{sec:src:14.10}, where the second layer is small and the pairing has corank at most one, and the further results of this kind in \cref{app:PB3:nonunit} for a small second layer or a given active rank, are separate ranges.
They are not contained in the band of \cref{src:15.2}, and the condition that the second layer be large does not exclude them.
In particular the statements for normalized laws extend to pairings of the form $x_iu_j=\delta_{ij}c_i\ell$ whose factors $c_i$ are nonzero and need not be units.
Pairings of this form arise from the saturated lattices of an algebra over a valuation ring whose geometric fibers are local, as in the proof in \cref{sec:src:14.10}.
This extension is proved in \cref{app:PB3:nonunit}.
For a law over a general base ring, however, the hypotheses of \cref{src:15.2} must not be dropped by appeal to a statement about geometric fibers.
The law has to be normalized, or to have onto quadratic product and independent consequences.

Different values of $c$ are related by a deformation that splits off one direct factor of rank one and leaves a law with one more quadratic relation.
Recall that the socle of a local algebra is the annihilator of its radical.
The deformation removes a socle vector $w$ that lies in the quadratic layer $W$; we say that it cleaves $w$.
We state it for structural laws of any type.

\begin{lemma}\label{src:15.2:lem1}
Let $C=A1\oplus V\oplus W\oplus L$ be a structural law over $A$.
Suppose given linear maps $\lambda\colon V\to A$ and $\phi\colon W\to A$ and an element $w\in W$ such that
\[
\phi(\beta(xy))=\lambda(x)\lambda(y)\quad(x,y\in V),\qquad \phi(w)=1,\qquad \mu(w)=0,
\]
and such that $\ker\phi$ is free.
Over $A[t]$ change the products involving $w$ to
\[
wx=t\lambda(x)w\quad(x\in V),\qquad w^2=t^2w,\qquad w\ker\phi=wL=0,
\]
and keep all other products, including their components along $w$.
\begin{enumerate}[label=(\roman*)]
\item The new products define a commutative associative unital law over $A[t]$, and at $t=0$ it is the original law.
\item Over $A[t,t^{-1}]$ the element $w/t^2$ is an idempotent that generates a split direct factor of rank one.
The complementary factor is the base change of the quotient law $C/Aw$, a structural law of type $(1,e,h-1,g)$.
\end{enumerate}
\end{lemma}

\begin{proof}
Since $\phi(w)=1$ we have $W=Aw\oplus\ker\phi$.
For $x,y\in V$ the original product is
\[
xy=\lambda(x)\lambda(y)\,w+\beta'(xy)+\tau(x,y),\qquad \beta'(xy)\in\ker\phi,\quad\tau(x,y)\in L,
\]
because the component of $\beta(xy)$ along $w$ is $\phi(\beta(xy))=\lambda(x)\lambda(y)$.
The hypothesis $\mu(w)=0$ says that $wV=0$ in the original law, so $w$ annihilates $V\oplus W\oplus L$ there.
At $t=0$ the new products involving $w$ are zero as well, so the new law at $t=0$ is the original one.

The new product is commutative by construction.
We check associativity on triples of elements taken from $V$, from $\{w\}$, from $\ker\phi$ and from $L$.
Let $x,y,z\in V$.
Then
\[
(xy)z=t\,\lambda(x)\lambda(y)\lambda(z)\,w+\mu(\beta'(xy))(z).
\]
The second term is the original triple product, which is symmetric in $x,y,z$ by associativity of the original law.
The first term, which is new, is symmetric as well.
Next,
\[
(xy)w=\lambda(x)\lambda(y)\,t^2w=x(yw),\qquad (xw)w=t^3\lambda(x)\,w=x(ww),
\]
so for triples that involve $w$ and elements of $V$ both bracketings give the same term in $t^2$ or in $t^3$.
Every remaining triple contains an element $u$ of $\ker\phi$ or of $L$.
In the new law $u$ annihilates $w$, $\ker\phi$ and $L$, and the product of $u$ with an element of $V$ lies in $L$, which annihilates $V\oplus W\oplus L$.
On the other hand the product of two elements of $V\oplus Aw$ lies in $Aw\oplus\ker\phi\oplus L$, which $u$ annihilates.
So both bracketings of such a triple are zero.
This proves (i).

Over $A[t,t^{-1}]$ put $\epsilon=w/t^2$.
Then $\epsilon^2=t^2w/t^4=\epsilon$, and
\[
\epsilon x=t\lambda(x)\,\epsilon\quad(x\in V),\qquad \epsilon\ker\phi=\epsilon L=0 .
\]
So the ideal generated by $\epsilon$ is $A[t,t^{-1}]\epsilon$, a free module of rank one, and the algebra is the product of this ideal and of the ideal generated by $1-\epsilon$.
The second factor is isomorphic to the quotient by $A[t,t^{-1}]w$.
This quotient has the basis $1$, $V$, $\ker\phi$, $L$, and its products are the original products with the component along $w$ removed.
They do not involve $t$.
Since $w$ annihilates the radical of the original law, $Aw$ is an ideal of $C$, and the quotient just described is the base change of $C/Aw=A1\oplus V\oplus\ker\phi\oplus L$.
This is a structural law of type $(1,e,h-1,g)$, which proves (ii).
\end{proof}

Suppose, in the situation of \cref{src:15.2:lem1}, that the quotient law $C/Aw$ has optimal multiplication rate over $A[t,t^{-1}]$.
The multiplication tensor of a product of two algebras is the direct sum of their multiplication tensors, and asymptotic rank is subadditive under direct sums, as in \cref{sec:src:14.9}.
So the deformed law has multiplication rate at most $1+(n-1)=n$ over $A[t,t^{-1}]$, where $n$ is the length of $C$.
The Laurent specialization lemma of \cref{sec:src:14.9} then gives rate at most $n$ for $C$ itself.
The quotient has one more quadratic relation than $C$.
In this sense a positive result for $c+1$ relations implies a positive result for $c$ relations, for laws that carry the data $\lambda$, $\phi$, $w$.

A given law need not carry such data.
\Cref{app:PB3:cleaving-data} shows that on the universal family of laws the data exist after a pure extension of the coefficient ring, under hypotheses stated there.
For one top direction the outcome is that a positive result at $c+1$ implies the positive result at $c$ for every $c\le e-2$; the precise conditions for the last step are given there as well.
In the opposite direction, the generic nonsmoothability of part (vi) of \cref{src:15.2}, established at the smallest value of $c$ in its range, propagates there by the same deformation to the larger values of $c$.
\Cref{app:PB3:cleaving-multitop} proves the corresponding statements for two top directions and for any fixed number of top directions, where the embedding dimension has to be larger.

The negative statement (vi) and its propagation are about smoothability and border rank over a field.
A nonsmoothable law, even one whose border rank exceeds its length, is not thereby proved to have asymptotic rank larger than its length.

\subsection{Two and three top directions}\label{sec:src:15.3}

For a top layer of rank two or three and few quadratic relations, the hypotheses on the quadratic product and on the pairing can be removed altogether.
This matters over a general base.
The structural law attached to an algebra with local geometric fibers, as in \cref{sec:src:14.10}, is built from saturated lattices over a valuation ring, and its quadratic product can fail to be onto over the residue field.
A theorem with no rank conditions applies to such a law directly.

\begin{theorem}\label{src:15.3}
Every structural law of type $(1,e,D_e-c,g)$, with no rank conditions on $\beta$ or $\mu$, over any nonzero commutative base ring has optimal multiplication rate in the following ranges:
\begin{enumerate}[label=(\alph*)]
\item $g=2$, $0\le c\le6$, $e\ge\max(1,2c)$;
\item $g=3$, $c=0$, every $e\ge1$;
\item $g=3$, $(e,c)=(6,1),(6,2),(7,1),(8,1)$.
\end{enumerate}
All corresponding field laws are geometrically smoothable.
Finite free algebras over arbitrary base rings whose geometric prime fibers are local with these radical Hilbert functions have optimal multiplication rate as well.
\end{theorem}

The proof has two parts.
On the laws with onto quadratic product and independent consequences, which we call the charts, the theorem is proved by a construction with points.
The passage from the charts to all structural laws is a count of dimensions over the strata on which the pairing has a given rank.
It does not assume that a deficient law can be repaired by an invertible change of coordinates.
The count shows that the deficient laws are too few to form a component of the space of all laws, so that an identity valid on the charts is valid everywhere.
The general form of this count is \cref{src:15.3:lem1} below, which shows how the argument works.

Let $k$ be an algebraically closed field.
Write $S=k[x_1,\dots,x_e]$ and let $S_d$ be its part of degree $d$, so that $V=S_1$, $\dim S_2=D_e$ and $\dim S_3=C_e$.
Fix $W=k^h$ and $L=k^g$, with $h=D_e-c$.
By \cref{sec:src:15.1}, the structural laws on these spaces are the triples formed by a quadratic product $\beta\in\Hom(S_2,W)$, a pairing $\mu\in\Hom(W,\Hom(S_1,L))$ and top corrections in $\Hom(S_2,L)$ for which the cubic array $\mu\beta$ is symmetric.
They form a closed subvariety of an affine space, which we call the compatible law incidence.
Put
\[
b=ge=\dim\Hom(S_1,L),\qquad d_0=hD_e+g(C_e-ce)+gD_e .
\]
We shall see that $d_0$ is the expected dimension of the incidence.
A pairing $\mu$ is called deficient if its rank $r$ is less than $b$.
The image of $\mu$ is a subspace of $\Hom(S_1,L)$, and we write $H$ for its annihilator in the dual space $S_1\otimes k^g$, where $k^g$ now stands for the dual of $L$.
So $H$ has dimension $q=b-r$.
Multiplying the first factor by quadratic forms gives a subspace $S_2H$ of $S_3\otimes k^g$, and we put
\[
B(H)=\dim(S_2H).
\]

\begin{lemma}\label{src:15.3:lem1}
With the notation above, let $1\le q\le b$.
\begin{enumerate}[label=(\roman*)]
\item If $H$ ranges in a locus of codimension $u$ in the Grassmannian $\operatorname{Gr}(q,b)$ on which $B(H)$ is constant, then the corresponding stratum of the compatible law incidence has dimension at most
\[
d_0-B(H)+q(c+b-q)-u .
\]
\item Write $q=ve+t$ with $0\le t<e$. Then
\[
B(H)\ge vC_e+C_e-\binom{e-t+2}{3}.
\]
\item Consequently, if $c+(g-1)e<C_e/e$, then all deficient strata have dimension strictly smaller than $d_0$.
\end{enumerate}
\end{lemma}

\begin{proof}
(i) Fix $H$ of dimension $q$ and put $r=b-q$.
The pairings whose image has annihilator $H$ are the surjections of $W$ onto the annihilator $H^{\perp}\subseteq\Hom(S_1,L)$ of $H$, a space of dimension $r$.
They depend on $hr$ parameters.
With the $q(b-q)-u$ parameters for $H$ this gives $r(h+b-r)-u$ parameters for the pairing; without the term $u$ this is the dimension of the variety of pairings of rank $r$.

Let $\mu$ be such a pairing and let $\beta$ be a quadratic product for which $\mu\beta$ is symmetric, so that $\mu(\beta(Q))(z)=\Phi(Qz)$ for a linear map $\Phi\colon S_3\to L$, the cubic array.
For every quadratic form $Q$ the map $z\mapsto\Phi(Qz)$ lies in the image $H^{\perp}$ of $\mu$.
Regarded as a linear form on $S_3\otimes k^g$, the cubic array therefore vanishes on $S_2H$.
The arrays with this property form a space of dimension $gC_e-B(H)$.
Conversely, let $\Phi$ be such an array.
Then $Q\mapsto\Phi(Q\,\cdot\,)$ maps $S_2$ into the image of $\mu$, so it lifts to a map $\beta\colon S_2\to W$ with $\mu\beta=\Phi$, and two lifts differ by an arbitrary element of $\Hom(S_2,\ker\mu)$.
Each compatible cubic array thus leaves $(h-r)D_e$ parameters for the quadratic product.
The top corrections are arbitrary and contribute $gD_e$ parameters.

The stratum has therefore dimension at most
\[
gC_e-B(H)+r(h+b-r)-u+(h-r)D_e+gD_e .
\]
Now $r(h+b-r)+(h-r)D_e=hD_e+r(h+q-D_e)=hD_e+(b-q)(q-c)$, because $b-r=q$ and $D_e=h+c$.
Moreover $(b-q)(q-c)=-gce+q(c+b-q)$, because $b=ge$.
The displayed number is thus $d_0-B(H)+q(c+b-q)-u$.

(ii) Choose a basis $\varepsilon_1,\dots,\varepsilon_g$ of $k^g$ and a monomial order on the free module $S\otimes k^g$, whose monomials are the elements $m\varepsilon_j$ with $m$ a monomial of $S$.
An echelonized basis of $H$ has $q$ distinct leading monomials of degree one, each of the form $x_i\varepsilon_j$.
If $\eta\in H$ has leading monomial $x_i\varepsilon_j$ and $m$ is a monomial of degree two, then $m\eta$ has leading monomial $mx_i\varepsilon_j$.
Elements with distinct leading monomials are linearly independent.
So $B(H)$ is at least the number of monomials $m'\varepsilon_j$ of degree three such that $m'$ is divisible by a variable $x_i$ for which $x_i\varepsilon_j$ is a leading monomial of $H$.
Let $q_j$ be the number of leading monomials of $H$ in the $j$th component.
The cubic monomials divisible by at least one of $q_j$ given variables are all cubic monomials except those in the remaining $e-q_j$ variables, so their number is $\varphi(q_j)$, where
\[
\varphi(m)=C_e-\binom{e-m+2}{3}.
\]
Hence $B(H)\ge\sum_j\varphi(q_j)$ with $\sum_jq_j=q$ and $0\le q_j\le e$.
The increments $\varphi(m+1)-\varphi(m)=\binom{e-m+1}{2}$ decrease with $m$.
So the sum does not increase when a unit is moved from one component to another that has at least as many leading monomials and fewer than $e$.
Repeating this, we reach the case where the counts are concentrated: $v$ components have $q_j=e$, one has $q_j=t$ and the others have $q_j=0$.
Since $\varphi(e)=C_e$ and $\varphi(0)=0$, the sum is then $vC_e+\varphi(t)$, which is the bound.

(iii) By (i) it suffices to show $q(c+b-q)<B(H)$ for every $q$ with $1\le q\le b$.
Put $\gamma=c+(g-1)e$, so that $\gamma<C_e/e$ by hypothesis and $c+b-q=\gamma+e-q$.
We use the identity
\[
\varphi(t)-\frac{t\,C_e}{e}=\frac{t(e-t)(2e-t+3)}{6}\qquad(0\le t\le e),
\]
which is checked by expanding both sides.
It shows $\varphi(t)\ge tC_e/e$.

Suppose first $v=0$, so that $q=t$ with $1\le t\le e-1$ and $e\ge2$.
Then $2e-t+3\ge6$, and the identity gives $\varphi(t)\ge tC_e/e+t(e-t)$.
Hence
\[
q(c+b-q)=t\gamma+t(e-t)<\frac{t\,C_e}{e}+t(e-t)\le\varphi(t)\le B(H).
\]
Suppose now $v\ge1$.
Then $c+b-q=\gamma-(v-1)e-t\le\gamma$.
If this number is not positive, then $q(c+b-q)\le0<C_e\le B(H)$.
Otherwise
\[
q(c+b-q)<\frac{q\,C_e}{e}=vC_e+\frac{t\,C_e}{e}\le vC_e+\varphi(t)\le B(H).
\]
In all cases the bound of (i) is smaller than $d_0$.
\end{proof}

When $c+(g-1)e=C_e/e$ the bounds (i) and (ii) no longer give a strict inequality for $q=e$.
In that case the strict estimate is recovered in \cref{app:PC2:equality} in one of two ways, under conditions stated there.
The subspaces $H$ of the form $S_1\otimes\varepsilon$, attached to a single line of outputs, form a locus of positive codimension, and the term $u$ gives the strict inequality.
For the other subspaces $H$ the space $S_2H$ is larger than the bound in (ii).
The small strata that remain exceptional are handled in \cref{app:PC2:exceptions} by explicit computations of $S_2H$ and by arguments on matrix pencils.

\begin{proof}[Outline of the proof of \cref{src:15.3}]
Step 1 (the charts).
For structural laws with onto quadratic product and independent consequences the theorem is proved in \cref{app:PC1:charts} by a construction with weighted points, for up to three top directions; the additional cases (c) use a variant without weights.
One starts from points at which the monomials of low degree form a basis of the functions.
One then adds independent extra weights, that is, linear combinations of point evaluations that annihilate the monomials of lower degree; they supply the top directions.
For $g=2$ and laws with quadratic relations, the points are taken on products of hyperboloids, except for four relations in characteristic two, where they are taken on the graph of four quadratic polynomials over $\F_{32}$; one uses that the cubic consequences of the relations are independent.
The additional cases (c) with three top directions are proved in \cref{app:PC1:extra}.

Step 2 (irreducibility of the incidence).
The compatible law incidence lies in the affine space of all triples $(\beta,\mu,\tau)$, which has dimension $hD_e+hge+gD_e$.
It is cut out by the equations that express the symmetry of $\mu\beta$.
The map $S_1\otimes S_2\to S_3$ has a kernel of dimension $eD_e-C_e$, and each element of the kernel gives $g$ equations, so there are $g(eD_e-C_e)$ associativity equations.
Every irreducible component of the incidence has therefore dimension at least
\[
hD_e+hge+gD_e-g(eD_e-C_e)=d_0,
\]
where we used $h=D_e-c$.
The open subset on which the pairing has full rank $b$ is irreducible of dimension $d_0$ when it is not empty.
It is the case $q=0$ of the count in the proof of \cref{src:15.3:lem1}, where the parameters are a surjective pairing, an arbitrary cubic array, a lift of it to a quadratic product, and the top corrections.
If all deficient strata have dimension smaller than $d_0$, every component meets this open subset.
The incidence is then irreducible of dimension $d_0$.

Step 3 (integrality).
The incidence is now a complete intersection of the expected height.
It is generically reduced: for a fixed surjective pairing the equations are independent linear conditions on $\beta$, so the incidence is smooth on the open subset of Step 2.
Being a complete intersection, it has no embedded primes.
Hence it is reduced and irreducible.
This holds over every algebraically closed field, so the geometric fibers of the incidence scheme over $\Z$ are integral.
Over $\Z$ the same comparison of heights excludes vertical associated primes.
Indeed every component of the scheme over $\Z$ has dimension at least $d_0+1$, while its fiber over a prime number has dimension $d_0$, so no component lies in a fiber, and a complete intersection has no embedded primes.
The coordinate ring of the incidence over $\Z$ is therefore a torsionfree domain, and its reduction modulo every prime number is a domain.

Step 4 (descent from the charts).
The laws with onto quadratic product and independent consequences form an open subset of the incidence that is not empty in any characteristic.
Localization of the coordinate ring to a chart of this open subset inverts an element that is nonzero modulo every prime.
Such a localization is injective, and it stays injective modulo every prime.
It is therefore additively pure, by the argument recalled in Step 5 of the proof of \cref{src:15.1}.
By \cref{src:2.5} the bound of Step 1, which holds over the localized ring, descends to the universal law over the whole incidence.
Every structural law of the given type over every ring is a base change of the universal law.
So the theorem established on the charts descends to all structural laws, and no condition of localization is imposed on the given law.

Step 5 (exceptions).
The exact dimension arguments for the ranges (a), (b), (c) are in \cref{app:PC2:exceptions}.
Not all of them fall under the hypothesis of \cref{src:15.3:lem1}(iii), and in small dimensions the open subset of Step 2 can be empty.
These exceptions are treated there case by case.

Step 6 (local geometric fibers).
For the last assertion one applies the local-to-global formula for valuation rings of \cref{sec:src:14.1} after the base change that provides the multiplication augmentation, as in \cref{sec:src:14.10}.
Over each valuation ring the saturated lattices give a structural law whose type is the Hilbert function of the generic fiber.
The free saturated layers may have a deficient quadratic product.
This is why the strengthening from the charts to all structural laws is essential here.
The details are given in \cref{app:PC2:prop7}.
\end{proof}

\subsection{Large top layers with quadratic relations}\label{sec:src:15.4}

We turn to the other end of the range of $g$.
Consider structural laws with onto quadratic product and independent consequences, and with $c$ quadratic relations, where $0\le c\le e$.
In every fiber the cubic forms that are consequences of the quadratic relations span a space of dimension $ce$, and the cubic map vanishes on them.
The image of the cubic map has therefore rank at most
\[
M=C_e-ce .
\]
The next theorem treats top layers of rank close to $M$.
In the first band the rank $g$ is at most $e-c$ below $M$.
A further row, where $g$ is $e-c+1$ below $M$, is obtained under an inequality between $c$ and $e$.

\begin{theorem}\label{src:15.4}
Let $h=D_e-c$ with $0\le c\le e$, let $M=C_e-ce$, and assume onto quadratic product and independent consequences in the sense of structural laws.
\begin{enumerate}[label=(\roman*)]
\item Over every nonzero commutative base ring the multiplication rate equals the length, with arbitrary top corrections and arbitrary rank of the cubic map, when
\[
g=M-l\ge1,\qquad 0\le l\le e-c .
\]
\item A further row
\[
g=M-(e-c+1)>0
\]
holds for $c\le3$ and $e-c\ge4$, and also for $c\ge4$ and $r=e-c\ge7$ satisfying
\[
\binom{c}{3}\le2\left(\binom{r-1}{3}-(r-3)-1\right)+(c-1)\left(\binom{r-1}{2}-1\right).
\]
In particular $3c\le2e-3$ suffices in this last range.
\item The corresponding field laws are geometrically smoothable.
\end{enumerate}
No claim is made for quadratic maps of deficient rank on this band of large top layers.
\end{theorem}

\begin{proof}[Outline of the proof]
For the first band the relations are normalized by pivots.
Each quadratic relation $Q_i$ has a square as its pivot monomial, and each of the $l$ cubic relations has a selected cubic pivot.
One varies the leading coefficients of the relations and, independently, the coefficients of their affine lower terms.
The points are taken in a product of coordinate grids: some coordinates take two values, some take three, and the remaining coordinates are free and range over affine lines.
On such a grid a coordinate restricted to two values satisfies an equation of degree two, and a coordinate restricted to three values satisfies an equation of degree three.
The monomials other than the leading pivots are linearly independent as functions on the grid; one sees this by interpolating in one variable at a time.
One chooses as many points, with independent evaluations, as the required length.

The incidence between points and relations is restricted to the open set where the Jacobians of the dependent coordinates are invertible.
There it is flat over the polynomial chart of leading coefficients, and it is not empty in any characteristic.
This gives a pure extension of the coefficient ring.
Over it, the function algebra of the points with its multiplication scaled by powers of $t$ is split when $t$ is invertible, and at $t=0$ it has the required associated graded law.
Arbitrary top corrections of $VV$ are obtained by lifting the coordinates of the points to the next order in $t$.
No coefficient of the given law is inverted in this step.
\Cref{app:PD:band} gives this argument in full.
The proof there includes the case in which the cubic map has arbitrary rank (\cref{app:PD:prop1}) and, for $c=0$, the case of redundant top directions (\cref{app:PD:prop3}).

For the further row in (ii), an additional cubic equation must be varied.
The differential of the enlarged problem is a matrix of the kind described in \cref{loc:S08:upper}, augmented by this equation, and \cref{app:PD:row} solves it on sparse grids in which the nodes of the triples of binary indices are moved off their coordinate subspaces.
The displayed inequality comes from a particular construction there, which uses two channels with supports of size six and independent representatives in a combined weighted incidence space (\cref{app:PD:lem20,app:PD:prop7}).
For large $e$ the inequality reaches the limit that a count of dimensions allows for this differential method (\cref{app:PD:rem1}).
It is not a general obstruction beyond that range.
\Cref{app:PD:triples} supplies $35$ supplementary triples of parameters in smaller embedding dimension, each verified by exact computation.
\end{proof}

\subsection{The full-square phase diagram}\label{sec:src:15.5}

We come to the full-square types $(1,e,D_e,g)$.
A local algebra of such a type has no quadratic relations, and its top dimension $g$ can be any number from $1$ to $C_e$.
The graded algebras of this type are easy to describe: one chooses a space of cubic relations of codimension $g$ in the cubic forms and sets all forms of degree four equal to zero.
For these types the question of universal smoothability has an almost complete answer.
There are two positive regions, at the two extremes of the top dimension.
In the first the top layer has dimension at most three.
In the second there are at most $e+3$ cubic relations.
Between them a count of dimensions shows that there are too many algebras for all of them to be limits of split algebras.

\begin{headline}
\begin{theorem}\label{src:15.5}
Let $e\ge5$.
\begin{enumerate}[label=(\roman*)]
\item Over an algebraically closed field of characteristic zero, or of any prime characteristic outside a fixed finite exceptional set independent of $e$, the radical Hilbert types $(1,e,D_e,g)$, $1\le g\le C_e$, of local algebras are universally geometrically smoothable precisely in the two intervals
\begin{equation}\label{eq:src:15.1}
1\le g\le3\qquad\text{or}\qquad C_e-e-3\le g\le C_e .
\end{equation}
\item The classification also holds in every prime characteristic through $89$, by a complete set of certificates, one for each residue, that are uniform in the embedding dimension.
\item On the intervening interval the generic graded local law is nonsmoothable, and its multiplication tensor has border rank greater than $1+e+D_e+g$ over the algebraically closed field, in every characteristic.
\item For the positive intervals, the corresponding structural multiplication laws with onto quadratic product have optimal asymptotic rate over every nonzero commutative algebra over each of the indicated prime fields, or over $\Q$ in characteristic zero.
Arbitrary rank of the cubic map and arbitrary quadratic top corrections are allowed.
\item The subintervals $1\le g\le3$ and $g\ge C_e-e-2$ have the stronger positive theorem over an arbitrary nonzero commutative base ring; the second subinterval retains the hypothesis of onto quadratic product.
The endpoint $g=C_e-e-3$, with three extra cubic relations, is proved over an arbitrary commutative base ring for the finite range of embedding dimensions that is certified separately.
\item The assertion at $g=C_e-e-3$ that is uniform in $e$ is not an integral theorem in mixed characteristic.
\end{enumerate}
\end{theorem}
\end{headline}

Part (i) concerns universal smoothability of a Hilbert type.
For $g$ between the two intervals it says that some local algebra of type $(1,e,D_e,g)$ is not smoothable, and (iii) says that the generic graded one is not.
It is not a claim that no algebra of an intermediate type is smoothable.

The exceptional set in (i) is a finite set of primes that is not determined.
By (ii) the classification holds for every prime up to $89$, so only larger primes can be exceptional.
The proof does not show that the exceptional set is empty.
The finite range of embedding dimensions in (v) is described in \cref{loc:S08:upper}; it reaches embedding dimension $36$.
The difference between (iv) and (v) is the base ring.
In (iv) the base is an algebra over one prime field, so that a single characteristic is involved.
In (v) the base is arbitrary, for instance $\Z$ or a ring of mixed characteristic.
At the endpoint $g=C_e-e-3$ the proof for all $e$ works one characteristic at a time and omits finitely many primes, and this is the reason for (vi).

The obstruction in (iii) is a statement about border rank at exponent one over a field.
It does not compare the asymptotic rank of these nonsmoothable algebras with their length, and it leaves open whether their multiplication has optimal rate.

The elementary count of dimensions in the proof of (iii) already separates the two positive regions, and it gives an independent check of the boundary in \eqref{eq:src:15.1}.
The quantity $g(C_e-e-g)-e(e+D_e)$ that appears there is positive for $4\le g\le C_e-e-4$, and at $g=3$ and at $g=C_e-e-3$ it equals $-2e-9$.
A negative value of the count proves nothing, and the positive statements are proved by the constructions of \cref{loc:S08:upper}.

We prove (iii) in full.
The idea is to compare two families inside the space of commuting matrices that describes algebras with a fixed monomial basis: the family of all graded local algebras of the given type, translated to an arbitrary point, and the closure of the family of algebras of $n$ distinct points.
The first has larger dimension than the second, so it cannot be contained in it.
A tensor of border rank at most $n$ with an invertible unit slice gives a point of the second family, and this turns the statement about smoothability into a statement about border rank.

\begin{proof}[Proof of the negative interval]
Let $k$ be an algebraically closed field of any characteristic and let $4\le g\le C_e-e-4$.
Write $S=k[x_1,\dots,x_e]$ with maximal ideal $\mathfrak m=(x_1,\dots,x_e)$ and part $S_d$ of degree $d$, and put $n=1+e+D_e+g$.

Step 1 (the family of local algebras).
At the origin in $k^e$ we parameterize the ideals whose relations of degree three form a subspace of cubics of codimension $g$, with all monomials of degree four and higher equal to zero.
For a subspace $U\subseteq S_3$ of codimension $g$ this is the ideal $I_U=U+\mathfrak m^4$.
The quadratic layer of $S/I_U$ is full, and $S/I_U$ is a local algebra with Hilbert function $(1,e,D_e,g)$.
Fix $g$ cubic monomials, called selected, and let $\mathcal G$ be the set of all $U$ such that the selected cubics give a basis of $S_3/U$.
This is a chart of the Grassmannian, an affine space of dimension $g(C_e-g)$, and in particular irreducible.
We translate the support by an independent vector $a\in k^e$, which contributes $e$ parameters: let $I_{U,a}$ be the image of $I_U$ under the substitution $x\mapsto x-a$.
The family $\mathcal F=\mathcal G\times k^e$ is irreducible of dimension $e+g(C_e-g)$.

Step 2 (multiplication matrices).
Let $\mathcal B$ consist of the monomials of degree at most two and the selected cubics.
It has $n$ elements.
For $(U,a)\in\mathcal F$ the monomials of $\mathcal B$ in the variables $x-a$ form a basis of $S/I_{U,a}$.
The monomials of $\mathcal B$ in the variables $x$ differ from them by a triangular matrix with ones on the diagonal, so they form a basis as well.
Let $X_i$ be the matrix of multiplication by $x_i$ on $S/I_{U,a}$ in the basis $\mathcal B$.
Its entries are polynomial functions on $\mathcal F$.
We obtain a morphism $\Xi$ from $\mathcal F$ to the space $\mathcal M$ of $e$-tuples of square matrices of size $n$.
The matrices of multiplication by the generators determine the translated ideal, since $I_{U,a}$ is the set of polynomials $f$ for which $f(X_1,\dots,X_e)$ annihilates the coordinate vector of the unit.

Step 3 (the dimension of the image).
We claim that the closure of $\Xi(\mathcal F)$ has dimension $e+g(C_e-g)$.
On $S/I_{U,a}$ the element $x_i-a_i$ is nilpotent, so the characteristic polynomial of $X_i$ is $(t-a_i)^n$.
The coordinates $a_i$ of the support are therefore algebraic over the field generated by the matrix entries.
This holds also in a characteristic that divides $n$, where the extension is inseparable and $a_i$ itself need not be a rational function of the entries.
After adjoining the $a_i$, the coordinates of $U$ in the chart $\mathcal G$ are recovered rationally.
Indeed, for an omitted cubic monomial $m_j$, that is, a cubic monomial which is not selected, there are unique scalars $T_{kj}$ such that $m_j-\sum_kT_{kj}m_k$ lies in $U$, the sum being over the selected cubics $m_k$.
These scalars are the coordinates of $U$.
Evaluating at the unit gives
\[
m_j(X-a)\,\mathbf e=\sum_kT_{kj}\,m_k(X-a)\,\mathbf e ,
\]
where $\mathbf e$ is the coordinate vector of the unit and $X-a$ stands for the matrices $X_i-a_i$.
The vectors $m(X-a)\mathbf e$ with $m\in\mathcal B$ are linearly independent, so the $T_{kj}$ are obtained from this linear system by elimination.
The function field of $\mathcal F$ is thus algebraic over the function field of the closure of the image, and the two have the same dimension.

Step 4 (reduced points).
Let $p_1,\dots,p_n$ be distinct points of $k^e$ at which the evaluation matrix $E$ of the monomials in $\mathcal B$ is invertible.
Their algebra of functions has the basis $\mathcal B$, and the matrices of multiplication by the coordinate functions in this basis form a point of $\mathcal M$.
These points of $\mathcal M$ are the image of an open subset of $(k^e)^n$ under a morphism.
Their closure $\mathcal M_{\mathrm{red}}$ is therefore irreducible of dimension at most $en$.

Step 5 (smoothable algebras lie in the closure).
Consider the laws on $k^n$, in a basis whose first vector is the unit, for which the monomials of $\mathcal B$ in the next $e$ basis vectors form a basis of $k^n$.
This is an open condition: it says that a certain matrix, formed from the structure constants, is invertible.
On this open set the passage to the monomial basis is a regular map to $\mathcal M$.
It sends a law to the matrices of multiplication by those $e$ basis vectors, written in the monomial basis.
It sends a split law to the matrices of a set of $n$ distinct points as in Step 4, and it sends the law of $S/I_{U,a}$ in the basis $\mathcal B$ to $\Xi(U,a)$.
If $S/I_{U,a}$ is smoothable, its law lies in the closure of the split laws, hence in the closure of those split laws that belong to the open set.
By continuity $\Xi(U,a)$ then lies in $\mathcal M_{\mathrm{red}}$.
So if the entire family $\mathcal F$ were smoothable, the closure of $\Xi(\mathcal F)$ would be contained in $\mathcal M_{\mathrm{red}}$.

Step 6 (the count).
By Steps 3 and 4 this would force $e+g(C_e-g)\le en$.
The excess of the left side over the right side is
\[
e+g(C_e-g)-e(1+e+D_e+g)=g(C_e-e-g)-e(e+D_e).
\]
It is concave in $g$, and at the two endpoints $g=4$ and $g=C_e-e-4$ it equals
\[
\frac{e(e^2+3e-16)}{6}-16,
\]
which is positive for $e\ge5$.
Hence the excess is positive on the entire interval of integers $4\le g\le C_e-e-4$, and not every member of $\mathcal F$ is smoothable.
The smoothable members form a closed subset of the irreducible family $\mathcal F$, so the generic member is nonsmoothable.
Smoothability does not depend on the translation $a$.
Hence the generic graded local law of type $(1,e,D_e,g)$ is nonsmoothable.

Step 7 (border rank).
Consider tensors of format $n\times n\times n$ as bilinear maps $k^n\times k^n\to k^n$, and for a tensor $T$ and a vector $v$ let $T(v)$ be the matrix of $T(v,\cdot)$.
We normalize by a nonsingular unit slice.
Let $\mathbf e$ be the first basis vector.
On the open set where $T(\mathbf e)$ is invertible put $Y_i=T(\mathbf e)^{-1}T(\mathbf e_i)$ for the next $e$ basis vectors $\mathbf e_1,\dots,\mathbf e_e$.
On the smaller open set where the vectors $m(Y_1,\dots,Y_e)\mathbf e$ with $m\in\mathcal B$ form a basis, we write the $Y_i$ in this basis, each monomial being evaluated as a product of matrices in a fixed order.
This is a regular map to $\mathcal M$.
For the multiplication tensor of a law as in Step 5 it is the map of Step 5, because $T(\mathbf e)$ is then the identity.

Let $T$ be a tensor of rank at most $n$ in this open set, say $T(v)=\sum_{j=1}^{n}\alpha_j(v)\,c_j\beta_j$ with linear forms $\alpha_j,\beta_j$ and vectors $c_j$, where $c_j\beta_j$ denotes the matrix of rank one that sends a vector $u$ to $\beta_j(u)c_j$.
Since $T(\mathbf e)$ is invertible, the $c_j$ form a basis, the $\beta_j$ form a basis of the dual space, and $\alpha_j(\mathbf e)\ne0$.
So the tensor has independent factors on its two matrix legs.
Let $b_1,\dots,b_n$ be the basis dual to the $\beta_j$.
Then $T(v)b_j=\alpha_j(v)c_j$, and therefore
\[
T(\mathbf e)^{-1}T(v)\,b_j=\frac{\alpha_j(v)}{\alpha_j(\mathbf e)}\,b_j .
\]
The normalized slices are simultaneously diagonalizable.
The joint eigenvalues of $Y_1,\dots,Y_e$ on $b_j$ form a point $p_j\in k^e$.
Write $\mathbf e=\sum_j\lambda_jb_j$.
Then $m(Y)\mathbf e=\sum_j\lambda_jm(p_j)b_j$, and these vectors form a basis only if all $\lambda_j$ are nonzero and the evaluation matrix of $\mathcal B$ at $p_1,\dots,p_n$ is invertible.
In particular the points are distinct.
The linear map that sends $b_j$ to $\lambda_j^{-1}$ times the indicator function of $p_j$ carries $m(Y)\mathbf e$ to the function $m$ and $Y_i$ to multiplication by the $i$th coordinate.
So the matrices of the $Y_i$ in the monomial basis are the multiplication matrices of the reduced points $p_1,\dots,p_n$, a point of $\mathcal M$ as in Step 4.

This regular construction therefore carries the tensors of rank at most $n$ into $\mathcal M_{\mathrm{red}}$, and by continuity it carries the tensors of border rank at most $n$ in the open set into $\mathcal M_{\mathrm{red}}$ as well.
If the multiplication tensor of $S/I_{U,a}$ had border rank at most $n$, then $\Xi(U,a)$ would lie in $\mathcal M_{\mathrm{red}}$.
By Step 6 this fails for the generic member of $\mathcal F$.
So the bilinear multiplication tensor of the generic graded local law has border rank greater than $n$.
Multiplication tensors of higher order restrict to the bilinear one when the extra inputs are specialized to the unit, and restriction does not increase border rank.
This gives the asserted obstruction for border rank.
It does not compare the asymptotic rank rates of these nonsmoothable families.
\end{proof}

\subsection{The upper interval of the phase diagram}\label{loc:S08:upper}

It remains to describe how the positive statements of \cref{src:15.5} are proved.
For $C_e-e\le g\le C_e$ they are the case $c=0$ of \cref{src:15.4}(i), and the row $g=C_e-e-1$ is the case $c=0$ of \cref{src:15.4}(ii).
The rows $g=C_e-e-2$ and $g=C_e-e-3$ are new.
We call $g=C_e-e-k$ the $k$th extra cubic row, since a law in this row has $k$ more cubic relations than a law at the end of the first band.
For the first two extra cubic rows and for the third, the proof uses one common criterion.
The criterion uses points without weights.
It does not prescribe the leading forms of the relations in advance, which would lead to an overdetermined interpolation problem.
It asks only that the map from configurations of points to leading relations have a surjective differential at one configuration.
Most of the proof that the criterion holds is in \cref{sec:app:PE}, and we describe its structure here.

Set
\[
L_0=1+e+D_e,\qquad l=C_e-g,\qquad n=L_0+g .
\]
So $L_0$ is the number of monomials of degree at most two, which we call the lower monomials, $l$ is the number of cubic relations, and $n$ is the length.
Choose all $L_0$ lower monomials and $g$ selected cubic monomials as the evaluation basis $\mathcal B$.
The other cubic monomials form the set $\mathcal O$ of omitted cubics, of size $l$.
Take $n$ distinct points $x_1,\dots,x_n$ of affine space of dimension $e$, and write $x_{a,i}$ for the $i$th coordinate of $x_a$.
Let $E=E_{\mathcal B}$ be the square matrix whose rows are indexed by the points and whose columns are indexed by $\mathcal B$, the entry being the value of the monomial at the point.
Let $E_{\mathcal O}$ be the matrix of the values of the omitted cubics at the points.
Assume that $E$ is invertible and put
\[
T=E^{-1}E_{\mathcal O}.
\]
The rows of $T$ are indexed by $\mathcal B$ and its columns by $\mathcal O$.
For an omitted monomial $m_j$ put
\[
F_j=m_j-\sum_{m_i\in\mathcal B}T_{ij}\,m_i .
\]
By the definition of $T$ the polynomial $F_j$ vanishes at the $n$ points, so $F_1,\dots,F_l$ are relations of the set of points.
The part of $F_j$ of degree three is $m_j-\sum_kT_{kj}m_k$, the sum being over the selected cubics.
These forms span the cubic relations of the graded algebra to which the function algebra of the points degenerates.
The bottom $g$ rows of $T$, those indexed by the selected cubics, thus give the normalized leading relations.
They are the coordinates of this graded algebra in the chart $\mathcal G$ of the proof of the negative interval.

Now let the points vary.
The matrix $T$ is determined by $ET=E_{\mathcal O}$.
We differentiate this identity with respect to the coordinate $x_{a,i}$.
Only the row $a$ of $E$ and of $E_{\mathcal O}$ depends on this coordinate, and the derivative of its entry in the column of a monomial $m$ is $\partial_im(x_a)$.
The derivative of $E_{\mathcal O}-ET$ with $T$ held fixed therefore has the single nonzero row $a$, with the entry $\partial_iF_j(x_a)$ in column $j$.
Hence $\partial T_{kj}/\partial x_{a,i}=(E^{-1})_{k,a}\,\partial_iF_j(x_a)$, where the coefficients of $F_j$ are treated as constants in $\partial_iF_j$.
The Jacobian matrix of the map from configurations to normalized leading relations is therefore
\begin{equation}\label{eq:src:15.2}
J_{(j,k),(a,i)}=(E^{-1})_{k,a}\,\partial_iF_j(x_a),
\end{equation}
where $k$ indexes the bottom rows.
It has $gl$ rows, indexed by the pairs $(j,k)$, and $ne$ columns, indexed by the pairs $(a,i)$.
We call $J$ the point-kernel matrix of the configuration.
The criterion is that $J$ be onto at some configuration.

There is an equivalent form.
Regard all coefficients $T_{ij}$ of the relations as unknowns and consider the $nl$ equations $F_j(x_a)=0$.
A variation of the points and of the lower coefficients changes the value of $F_j$ at $x_a$ by
\[
\sum_{i}\partial_iF_j(x_a)\,\delta x_{a,i}-\sum_{m\ \mathrm{lower}}m(x_a)\,\delta T_{mj}.
\]
These are $nl$ linear forms in the variations, which we call the evaluation rows.
For each $j$ multiply the block of $n$ rows that belongs to $F_j$ by $E^{-1}$.
Since $E^{-1}E$ is the identity, the variations $\delta T_{mj}$ of the lower coefficients then occupy the $L_0$ lower positions, one in each position, and the remaining $g$ positions contain the rows $(j,k)$ of $J$.
Multiplication by $E^{-1}$ thus eliminates the lower $L_0$ positions and nothing else.
So $J$ is onto if and only if the $nl$ evaluation rows are onto, when the variations of the lower coefficients of each relation are adjoined to the variations of the points.

Surjectivity of $J$ at one configuration is a sufficient differential condition for the map from configurations to normalized leading relations to be dominant, in any characteristic.
Indeed, choose a nonzero minor of $J$ of size $gl$, translate the configuration to the origin, and restrict the map to the coordinates of the minor.
The Jacobian of the restricted map is invertible at the point, so the target coordinates can be solved for by formal inverse power series there.
It follows that the homomorphism from the polynomial ring in the $T_{kj}$ to the coordinate ring of the configurations, which we call the coefficient ring map, is injective over the field in question.

Suppose the criterion holds in every characteristic.
The coefficient ring map of the integer coordinate rings is then injective over $\Q$ and modulo every prime.
These rings are torsionfree, so cancellation of prime powers and integer Smith form give additive purity over $\Z$, as in Step 5 of the proof of \cref{src:15.1}.
If the criterion is known over a single prime field, which may be $\Q$, the coefficient ring map over this field is an injection of vector spaces.
Such an injection is itself additively pure.
In the first case the descent of \cref{src:2.5} applies over $\Z$ and gives results over arbitrary commutative rings.
In the second case it gives results for algebras over the prime field.

The law to which descent is applied is obtained as before.
For $m\in\mathcal B$ let $v_m$ be the vector of the values of $m$ at the points.
The vectors $t^{\deg(m)}v_m$ are a basis of an algebra over the polynomials in $t$, the evaluation algebra.
After inverting $t$ it is the split algebra of functions on the points.
At $t=0$ it specializes to the graded law with the normalized leading relations $T_{kj}$: a product of two basis vectors whose degrees add up to at least four is a combination of the basis vectors with coefficients divisible by $t$, and a product equal to $t^3$ times the values of an omitted cubic $m_j$ reduces at $t=0$ to $\sum_kT_{kj}\,t^3v_{m_k}$.
The Laurent specialization lemma of \cref{sec:src:14.9} bounds the rate at $t=0$ by $n$, and descent along the coefficient ring map gives the bound for the universal graded law.
Top corrections and cubic maps of arbitrary rank are obtained in \cref{app:PE1:corrections} by specialization from the universal chart with onto quadratic product, as for \cref{src:15.4}.

This is the algebraic reason for part (vi) of \cref{src:15.5}.
For the third extra cubic row the criterion is proved for all $e$ in characteristic zero and in characteristic $p$ for all but finitely many $p$.
This gives purity over each of these prime fields separately.
It does not give purity over $\Z$, and so the result over a field as base is not automatically a result in mixed characteristic.

The criterion is established by induction on the number of coordinates.
For integers $s\ge1$ and $k\ge1$ write $\mathcal P_{s,k}$ for the statement that the criterion above holds in embedding dimension $s$ at $g=C_s-s-k$.
In this notation the letter $k$ is the number of the extra cubic row; it is no longer a row index as in \eqref{eq:src:15.2}.
One passes from $s$ to $s+1$ by inserting a new coordinate $y$.
The old points keep $y=0$.
New points are placed in the two layers $y=1$ and $y=b$, where $b$ is a parameter different from $0$ and $1$.
In the layer $y=1$ they lie over a set $X_1$ of the old space that is unisolvent for quadratics, which means that every function on $X_1$ is the restriction of a unique polynomial of degree at most two.
In the layer $y=b$ they lie over a set $X_b$ that is unisolvent for affine functions in the same sense.
So $X_1$ has $1+s+D_s$ points and $X_b$ has $s+1$ points.
Together these are $(s^2+5s+4)/2$ new points, which is the increase of the length from $s$ to $s+1$ for fixed $k$.

Let $H_j$ be the old leading cubics, that is, the old relations, which are cubic polynomials in the old coordinates that vanish at the old points.
Write $I_{X_1,2}f$ for the polynomial of degree at most two that agrees with $f$ on $X_1$, and $I_{X_b,1}f$ for the affine polynomial that agrees with $f$ on $X_b$.
Interpolate
\[
C_j=-I_{X_1,2}H_j,\qquad B_j=-I_{X_b,1}(H_j+bC_j)/(b(b-1)),\qquad A_j=C_j-B_j .
\]
Here the subscript $j$ labels a relation, and $C_j$ is not one of the binomial coefficients $C_s$.
The new equations are
\[
Q_j=H_j+yC_j+(y^2-y)B_j\qquad\text{and}\qquad Q_y=y(y-1)(y-b).
\]
They vanish at all points.
For $Q_y$ this is clear.
At $y=0$ we have $Q_j=H_j$, which vanishes at the old points.
At $y=1$ we have $Q_j=H_j+C_j$, which vanishes on $X_1$ by the choice of $C_j$.
At $y=b$ we have $Q_j=H_j+bC_j+b(b-1)B_j$, which vanishes on $X_b$ by the choice of $B_j$.
Since $Q_j=H_j+yA_j+y^2B_j$, the polynomial $A_j$ is the derivative of $Q_j$ with respect to $y$ at $y=0$.

The cubic $y^3$ is the only new omitted cubic.
The new evaluation basis consists of the old one, of the monomials $ym$ with $m$ of degree at most two in the old coordinates, and of the monomials $y^2m$ with $m$ of degree at most one.
Its evaluation matrix is invertible by the unisolvency of the two layers.
Indeed the new monomials vanish at the old points, so it suffices to consider a combination $yp+y^2q$ of new monomials that vanishes at the new points, with $p$ of degree at most two and $q$ of degree at most one.
On the layer $y=1$ it equals $p+q$, so $p+q=0$ by the unisolvency of $X_1$.
On the layer $y=b$ it then equals $b(b-1)q$, so $q=0$ by the unisolvency of $X_b$, and hence $p=0$.

It remains to show that the evaluation rows of the new configuration are onto.
The variations of the new points and of the lower coefficients that involve $y$ give independent directions.
Besides these, each old variation $q$ of $Q_y$, a polynomial of degree at most two in the old coordinates, is transported: together with $q$ in $Q_y$ one applies the simultaneous variation $[A_jq]_{\le2}/b$ in each $Q_j$, where $[\,\cdot\,]_{\le2}$ denotes the part of degree at most two.
The formula is necessary to keep the old evaluation rows zero.
One scales the new points by a parameter $\rho$.
The variation of the old equation in $y$ is cancelled by $-q(x/\rho)/b$, its effects of degree at most two are cancelled by the displayed lower correction, and an invertible old minor, which exists by the induction hypothesis, is used for the bounded residual.
Dividing the new rows by $\rho^3$ makes the last compensation vanish at $\rho^{-1}=0$.
Thus a full minor of the transported system has a nonzero leading coefficient, and it is nonzero at a common regular choice of the parameters.
For $k=3$ the residual system that is isolated in this way has $3(s^2+5s+4)/2$ rows, three times the number of new points, and just three more columns.
This argument, including the list of the columns, is proved in \cref{app:PE1:induction}.
It is independent of a choice of analytic limit, and it involves no division by the characteristic.

The remainder of the positive proof consists of the following parts, which lead from finitely many verified cases to statements uniform in $e$.
They are constructive calculations with coefficients, and none of them is an assertion that a property holds generically because it was observed in samples.
The full formulas and the selected determinants are reproduced in \cref{sec:app:PE}, and the data of the certificates are in the certificate archive that accompanies the paper.

Firstly, the induction needs starting cases, and the positive bands in small embedding dimension have to be covered directly.
\Cref{app:PE1:start} constructs finitely many configurations for which the criterion holds in every characteristic.
The certificates use selected minors of integer matrices and their greatest common divisor, computed exactly.
Every prime that divides the gcd has a separate exact witness of full rank over a specified finite extension of the prime field.
These cases cover the positive bands in small embedding dimension and start the transported induction.
For the third extra cubic row an extended chain of them reaches embedding dimension $36$.
This is the finite range in part (v) of \cref{src:15.5}, where the result holds over arbitrary commutative base rings, with the hypothesis of onto quadratic product.
Three of the direct certificates, for $(e,g)=(8,109)$ and $(10,207)$ on the third extra cubic row and for $(11,273)$ on the second, are described in the written proofs but are not among the certificate files distributed with the paper; \cref{app:PE1:gap1} says what this leaves unchecked.

Secondly, for the second extra cubic row \cref{app:PE2:row2} reduces the differential of the step with two layers to Fourier blocks for a cyclic group.
The size of these blocks is constant, that is, it does not grow with the embedding dimension.
We call the block of a character $\lambda$ of the cyclic group a mode.
The blocks are shown to be nonsingular for every sufficiently large embedding dimension in characteristic zero, and then for all embedding dimensions over a fixed localization of $\Z$.
The finitely many remaining characteristics are supplied separately.
They include the inseparable case of cycles of even length, which is treated by an explicit unipotent argument in the group algebra.
This proves $\mathcal P_{e,2}$ in every characteristic, and hence the upper interval starting at $g=C_e-e-2$ over an arbitrary base ring.

Thirdly, for the third extra cubic row \cref{app:PE3:char0} uses a cubic with three components and a determinant identity for the blocks over $\Q$.
Some modes are treated apart from the general ones, and we call them special.
The degrees of the special modes, together with an explicit inequality for the leading term on the unit circle, prove $\mathcal P_{e,3}$ in characteristic zero for all growing embedding dimensions.
Combined with the finite starting cases this gives the full band in characteristic zero.

Fourthly, in positive characteristic several distinct constructions are used.
Three of them are cyclic and separable, which means that the length of the cycle is prime to the characteristic; they are called the global squarefree, the reciprocal and the local squarefree construction, and they are given in \cref{app:PE3:separable}.
A further one, with an appended coordinate, treats the old lengths that are divisible by the characteristic; it is given in \cref{app:PE4:appended}.
It uses a separable cycle of length one less.
Its exceptional blocks have rank ceilings: their rank is at most $43$ in characteristic two when the parameters lie on a curve that is specified in \cref{app:PE4:appended}, and at most $39$ in the specialization to odd characteristic.
These ceilings are proved by kernel identities, symbolic in characteristic two and rational in odd characteristic, which hold identically and are not just checked at a sample.
The induced first jet, of dimension two or six, then lifts to full rank by local pivot elimination and a nonzero leading minor.
Each mode has a nonempty open set of parameters on which its determinant does not vanish.
Over the algebraic closure one may take a common regular parameter in the intersection of these finitely many open sets.
One does not choose different parameters for different modes.

Fifthly, one needs certificates that the determinants have no common root.
They are described in \cref{sec:app:PE5:method,sec:app:PE5:affine}.
They use rational determinants with masks, that is, factors that remove the forbidden roots and no others.
In a general mode the numerator is affine in a quantity $H$ attached to the mode, its mode residue, and the denominator is independent of $H$.
One eliminates $H$ by two-by-two determinants of the coefficients, eliminates the character $\lambda$ by exact resultants, and takes polynomial greatest common divisors in the variable $z$ that stands for a primitive root of unity.
A constant gcd on the domain of permitted roots certifies all modes that occur.
The special modes have their own gcd certificates in one variable.
The evaluations of determinants and resultants in two variables use the full grid required by the degree bounds, in a field containing the coefficients, and not a smaller sample (\cref{app:PE5:lem5}).
An independent symbolic computation of the resultants was carried out for a part of the residue states (\cref{app:PE5:rem6}); the proofs do not use it.
\Cref{app:PE5:gcd} shows that these certificates are valid uniformly outside a fixed finite set of primes.
For all large separable lengths the permitted primitive roots exceed a uniform bound on the degrees at which the certificate can fail.
The bounded smaller lengths exclude only finitely many primes, through nonzero integer minors in characteristic zero.
The inseparable construction with an appended coordinate has a fixed nonzero integer that detects the excluded primes.

Sixthly, \cref{app:PE5:primes} covers the primes through $89$ explicitly.
For each such prime the cases are indexed by residues, the residue $0$ being the inseparable one, where the old length is divisible by the prime.
For the primes from $31$ to $89$ the global modes cover all residue states except $0,1,2,4$, and three local states with their special modes cover $1,2,4$.
For the primes from $5$ to $29$ the global construction covers every residue except $0,1,2$, and the local construction covers $1$ and $2$.
In characteristic $3$ only the local construction is used, and in characteristic $2$ the reciprocal construction treats the odd lengths.
The interior and the exceptional states of the appended construction cover the inseparable residue.
\Cref{tab:PE5:primes} lists the constructions used for each prime.
The case of characteristic $83$ and residue $2$ is among those certified, so there is no gap at $83$.
These exact computations, together with the proof that is uniform in the embedding dimension, give the range of small primes asserted in part (ii) of \cref{src:15.5}.
They do not prove that the fixed finite exceptional set is empty.

The lower interval $1\le g\le3$ is the band of small top layers: it is the case $c=0$ of \cref{src:15.3} for $g=2,3$ and of \cref{src:15.2} for $g=1$.
The top array can be reduced to any larger positive dimension by means of the corresponding chart of points and relations, and the proofs for the upper band include arbitrary redundant top directions, as stated.
No part of the proof uses the generic count of dimensions as a sufficient condition for smoothability.
This proves the positive classification, with the qualifications on the base field or base ring that are stated in \cref{src:15.5}.

\subsection{Geometric components that do not coalesce}\label{sec:src:15.6}

Several results above, and those of \cref{sec:src:14.9,sec:src:14.10}, apply to finite free algebras whose geometric prime fibers are local.
This hypothesis has a useful extension to fibers with several local factors.
What is needed is that the factors stay apart under specialization: two local factors of the geometric fiber at one prime must not merge into a single local factor at a prime in its closure.
The proof separates the factors over a strictly henselian base, where idempotents lift from the closed fiber.

In the next statement, a class of local algebras over algebraically closed fields is called an established class if one of the theorems referred to above proves optimal multiplication rate, over every nonzero commutative base ring, for all finite free algebras whose geometric prime fibers are local and belong to the class.
Examples are the classes in \cref{sec:src:14.9,sec:src:14.10}, in \cref{src:15.1}(iii) and in the last assertion of \cref{src:15.3}.

\begin{proposition}\label{src:15.6:prop1}
Let $C$ be a finite free commutative algebra over a nonzero commutative ring $A$.
For a prime $\mathfrak p$ of $A$ let $n(\mathfrak p)$ be the number of local factors of the geometric fiber of $C$ at $\mathfrak p$.
Assume that this number is constant along every specialization from a prime to a maximal ideal, that is, $n(\mathfrak p)=n(\mathfrak m)$ whenever $\mathfrak p\subseteq\mathfrak m$ and $\mathfrak m$ is maximal.
If each geometric local factor belongs to an established class, then $C$ has optimal multiplication rate over $A$: its rate is the free length.
\end{proposition}

\begin{proof}
By the local-to-global formula of \cref{src:3.1} it suffices to bound the rate after localization at each maximal ideal $\mathfrak m$ of $A$.
The strict henselization $B$ of $A_{\mathfrak m}$ is faithfully flat over $A_{\mathfrak m}$, hence a pure extension, and by \cref{src:2.4} the rate over $A_{\mathfrak m}$ equals the rate over $B$.

The residue field of $B$ is separably closed.
The closed fiber of $C\otimes_AB$ is a product of local algebras, and each of them stays local over an algebraic closure of the residue field.
Their number is therefore $n(\mathfrak m)$.
Since $B$ is henselian and $C\otimes_AB$ is finite over $B$, the complete system of orthogonal idempotents of the closed fiber lifts.
We obtain a decomposition
\[
C\otimes_AB=C^{(1)}\times\dots\times C^{(N)},\qquad N=n(\mathfrak m),
\]
in which each $C^{(i)}$ is a direct summand of a finite free module over the local ring $B$ and is not zero.
So each $C^{(i)}$ is a finite free $B$-algebra of positive rank.

Let $\mathfrak q$ be a prime of $B$ and let $\mathfrak p$ be its preimage in $A$, a prime contained in $\mathfrak m$.
The geometric fiber of $C\otimes_AB$ at $\mathfrak q$ is obtained from the geometric fiber of $C$ at $\mathfrak p$ by an extension of algebraically closed fields, so it has $n(\mathfrak p)$ local factors.
It is the product of the geometric fibers of the $C^{(i)}$ at $\mathfrak q$.
Each of these is nonzero, hence contributes at least one local factor.
By hypothesis $n(\mathfrak p)=n(\mathfrak m)=N$.
The constancy of the total count thus forces exactly one local factor for every summand: every geometric prime fiber of every $C^{(i)}$ is local.

These fibers are geometric local factors of fibers of $C$, so they belong to the established classes.
We apply the theorem for geometrically local fibers to each summand, and find that $C^{(i)}$ has optimal multiplication rate over $B$.
The multiplication tensor of the product is the direct sum of the multiplication tensors of the factors, and asymptotic rank is subadditive under direct sums, as in \cref{sec:src:14.9}.
So the rate of $C\otimes_AB$ over $B$ is at most the sum of the ranks of the $C^{(i)}$, which is the rank of $C$.
Purity returns this bound to $A_{\mathfrak m}$ and the local-to-global formula returns it to $A$.
The lower bound is \eqref{eq:src:4.1}.

A summand of length at most ten whose geometric fibers are smoothable can be handled instead by \cref{src:4.3}, even if its local components coalesce.
\end{proof}

The proof lifts idempotents from the closed fiber, where the number of components is known.
It does not assume that an idempotent of a generic fiber extends across a degeneration in which its component disappears.

We close the section with what the results do not cover.

\begin{remark}\label{src:15.6:rem1}
The results for one top direction do not close all the narrow gaps between the positive and the negative range when the embedding dimension grows.
Laws with a large top layer and additional quadratic relations need the assumption of independent consequences made in \cref{src:15.4}.
The theorem for the third extra cubic row does not establish optimal multiplication rate for arbitrary base rings of mixed characteristic, or for all algebras whose geometric prime fibers are local of the types in question, without additional structural control.
The obstruction from the count of dimensions is a result about border rank at exponent one over a field, and nothing more.
With these distinctions in mind, the phase diagram of \cref{src:15.5} should not be mistaken for a resolution of the general problem of the asymptotic rank of multiplication.
\end{remark}

\part{Computing with implicit integer coefficient arrays}\label{part:II}
\section{Deterministic integer identity testing and exact coefficient moments}\label{sec:src:5}

Part~I was about tensors over a ring.
The object of this part is a polynomial given by an arithmetic circuit.
The circuit is small, while the array of coefficients of the polynomial can be exponentially longer than the circuit.
The introduction asked which operations on such an array can be carried out without writing the array down.
This section takes up that question for circuits with integer constants.
The operations are, in increasing generality: deciding whether the array is zero, computing the sum of the squares of its entries, and computing the sum over all positions of the product of the entries of several arrays.

Deciding whether a circuit computes the zero polynomial is the polynomial identity testing problem, PIT for short.
Two circuits compute the same polynomial when their difference passes this test.
A deterministic algorithm can always expand the polynomial into monomials, but a polynomial of degree $d$ in $t$ variables can have $\binom{t+d}{d}$ of them.
Over the integers the question becomes the computation of a single number.
A sum of squares of integers vanishes only when every summand vanishes, so the polynomial is zero if and only if the sum of the squares of its coefficients is zero.
This sum pairs the coefficient array with a second copy of itself.
The hard part is to carry out the pairing without expanding either copy into its monomials.
A circuit yields its polynomial as a sum of many products, with gates shared between them and with cancellation, and two of these products will in general divide the variables among their factors in unrelated ways.

Chukhin, Gajulapalli, Golovnev and Mihajlin \cite{CGGM26} use an integer coefficient contraction to obtain a deterministic identity test for low degree with exponent $5d/6$ in the alphabet size.
Their test already has a positive contraction and a balanced split of the degree.
We split the degree further.
The output is written as a sum of products, each with few factors of small degree, where the number of factors grows slowly with $d$.
The pairing of two such products reduces to contractions of tensor networks with one vertex for each factor, and we evaluate these with the fast contraction algorithms of three recent manuscripts \cite{Claude26,OpenAI26,WW26}.
When variables are repeated, the coefficient array is replaced by a symmetric array indexed by ordered lists of variables, whose sum of squares again vanishes only for the zero polynomial.

The resulting test is \cref{src:5.9}.
For a circuit of encoding length $S$ and degree at most $d$, in $t$ variables and with coefficients bounded by $2^L$, it runs in time
\[
  (S+d+L+\log(2t))^{O(d^{1/4})}\,2^{O\left(d\log(2t)/\sqrt{\log(2d)}\right)} .
\]
When $d\le t^{1-\varepsilon_0}$ and $S$, $L$ are polynomially bounded, the logarithm of this bound is $o(d\log t)$ as $d\to\infty$, while the logarithm of the number of monomials is of order $d\log t$.
\Cref{src:5.11} reaches the same exponent in polynomial space when $S$, $L$ and $t$ are polynomial in $d$.
The algorithm outputs the sum of squares itself, and the same method computes the moments of \cref{src:5.15}, which are sums over all positions of products of entries of a fixed number of arrays.
Moments of order at most four are enough to check that a supplied array is the coefficientwise product of two others, and \cref{src:5.18} uses this to verify a Boolean circuit gate by gate.

Three statements of this section are imported from the manuscripts just cited, namely \cref{src:5.2,src:5.3,src:5.4}.
We state them with the hypotheses that our reductions use, which include bounds on the cost of a local entry and on the precision, and we do not reprove them.
The time bounds of \cref{src:5.9,src:5.11,src:5.12,src:5.15,src:5.17} depend on them.
The splitting lemmas, the two norm identities and the constructions of \cref{sec:src:5.7} do not.
\Cref{src:5.16} gives a weaker saving for the moments by an elementary argument that uses none of the imported results.
None of these results is a polynomial time identity test: the bounds count the degree and the size of the coefficients at their numerical values.

\subsection{Circuits, coefficient arrays and resources}\label{sec:src:5.1}

This subsection fixes the form of the input and the quantities in which running times are measured.
The point that needs care is the size of the numbers.
A short circuit can produce degrees and integers that are far too large to write down, and every bound below is stated so that these are paid for.

A circuit is a directed acyclic graph.
Its leaves are variables $x_1,\dots,x_t$ and integer constants written in binary.
Every other gate has two children and forms their sum, their difference or their product; we call the first two kinds linear gates.
There is no division.
A gate may be used by any number of later gates, and we speak of a shared graph when we want to recall this.
Each gate $v$ computes a polynomial $f_v$ with integer coefficients, and the circuit computes the polynomial $f$ of its output gate.
We write $f=\sum_\alpha f_\alpha x^\alpha$, where $\alpha$ runs over exponent vectors, and call $(f_\alpha)_\alpha$ the coefficient array of $f$.
The problem is to decide whether $f$ is the zero polynomial.
The algorithm reads the circuit, so this is polynomial identity testing in its white-box form.

The coefficient array can be much longer than the circuit.
The polynomial
\[
  \prod_{i=1}^{d}\,(x_{i,1}+\dots+x_{i,m})
\]
has a circuit with $O(dm)$ gates and $m^d$ coefficients equal to one.
Degrees and integers can be large as well.
Squaring a variable $k$ times in succession takes $k$ gates and gives $x^{2^k}$, and squaring the constant $2$ in the same way gives the integer $2^{2^k}$.
So neither the degree nor the size of the coefficients is bounded in terms of the size of the circuit alone, and the input has to say how large they are.

\begin{definition}\label{src:5.1:def1}
The input to the identity test is a circuit together with four numbers.
The first is the total length $S$ in bits of the encoding of the circuit.
The second is an upper bound $d\ge 1$ on the degree of the output polynomial $f$.
The third is the declared number $t\ge 1$ of variables.
The fourth is a number $L\ge 0$ such that $2^L$ bounds the coefficient norm
\[
  \norm{f}_1=\sum_\alpha \abs{f_\alpha} .
\]
We call $L$ the height bound.
The bounds $d$ and $L$ are promises unless they are certified independently.
\end{definition}

All logarithms in bounds on bit cost are to base two, and running times count bit operations.
We call $S$, $d$, $t$ and $L$ the numerical parameters.
A bound is numerical when it is stated in these numbers themselves and not in the lengths of their binary expansions.
In particular, an input whose short syntax encodes an enormous formal degree does not have a small height parameter on that account.

Many of the circuits below have more structure.
Suppose the variables are divided into $d$ groups of size at most $m$, and write $x_{i,1},x_{i,2},\dots$ for the variables of group $i$.
We call $m$ the alphabet size.
A polynomial has full type if every nonzero monomial contains exactly one variable from each group.
The product displayed above is the basic example.
The coefficients of a polynomial $F$ of full type are indexed by the choices of one variable in each group.
We write $F[u]$ for the coefficient of $x_{1,u_1}\cdots x_{d,u_d}$, so that the coefficient array is indexed by $u\in[m]^d$; when a group has fewer than $m$ variables the array is padded with zeros.
The coefficient array is then a tensor of order $d$, and the circuits that keep this structure visible at every gate are the following.

\begin{definition}\label{src:5.1:def2}
A circuit whose variables lie in $d$ groups is syntactically set-multilinear if each gate has a type, which is a subset of the groups, and the types obey the following rules.
A variable has the type that consists of its own group.
Constants have empty type.
A linear gate combines two children of equal type and has that type.
A multiplication gate joins two children of disjoint types, and its type is their union.
A gate that is identically zero may be given any compatible type.
\end{definition}

By induction over the gates, every nonzero monomial at a gate of type $I$ contains exactly one variable from each group of $I$ and no other variable.
We call a polynomial with this property set-multilinear of type $I$, and we speak of typed circuits and typed polynomials for short.
If $G$ is such a polynomial and $w$ assigns a label $w_i$ to each group $i\in I$, we write $G[w]$ for the coefficient of $\prod_{i\in I}x_{i,w_i}$ in $G$.
The output of a syntactically set-multilinear circuit is taken to have the full type $[d]$.
For these circuits the degree parameter is the number $d$ of groups, the alphabet size $m$ takes the place of the number $t$ of variables, and $S$ and $L$ keep their meaning.

The height bound $L$ need not be taken on trust.
It can be computed from the syntax of the circuit, at the price of using a degree that also counts the constants.
The next lemma gives such a bound, and \cref{src:5.18} will rely on it.

\begin{lemma}\label{src:5.1}
Let the absolute value of each constant leaf be at most $2^b$.
Define the complete formal degree $D_v$ of a gate $v$ to be one for every leaf, the maximum of the child degrees at a linear gate, and their sum at a product.
If the circuit has $s$ gates, then the polynomial $f_v$ at every gate $v$ satisfies
\[
  \norm{f_v}_1\le 2^{(b+s+1)D_v}.
\]
Thus $L=(b+s+1)D_{\mathrm{out}}$, where $D_{\mathrm{out}}$ is the complete formal degree of the output gate, is a safe numerical height bound for the output.
\end{lemma}

\begin{proof}
The coefficient norm is subadditive and submultiplicative:
\[
  \norm{f\pm g}_1\le\norm{f}_1+\norm{g}_1,\qquad \norm{fg}_1\le\norm{f}_1\,\norm{g}_1 .
\]
The second inequality holds because each coefficient of $fg$ is a sum of products of a coefficient of $f$ with a coefficient of $g$, and each such product occurs in one coefficient only.

Number the gates $1,\dots,s$ in a topological order, leaves included, so that the children of a gate come before it.
Write $f_i$ and $D_i$ for the polynomial and the complete formal degree of gate $i$.
We prove by induction on $i$ that
\[
  \norm{f_i}_1\le 2^{(b+i+1)D_i}.
\]
Since $i\le s$, this gives the assertion.
We use $b\ge 0$, so that the exponents below grow with the index of the gate and with its degree.

At a leaf $D_i=1$.
A variable has norm $1$ and a constant has norm at most $2^b$, and both are at most $2^{b+i+1}$.
Let gate $i$ be linear with children $j,k<i$.
Then $D_j,D_k\le D_i$ and $j+1,k+1\le i$, so each child has norm at most $2^{(b+i)D_i}$.
The gate at most doubles the greater of the two bounds,
\[
  \norm{f_i}_1\le 2\cdot 2^{(b+i)D_i}\le 2^{(b+i+1)D_i},
\]
and the last step fits because $D_i\ge 1$.
Let gate $i$ be a product with children $j,k<i$.
The bounds multiply and the degrees add:
\[
  \norm{f_i}_1\le 2^{(b+j+1)D_j}\cdot 2^{(b+k+1)D_k}\le 2^{(b+i)(D_j+D_k)}=2^{(b+i)D_i}\le 2^{(b+i+1)D_i}. \qedhere
\]
\end{proof}

The degrees $D_v$ can be exponentially large in $s$.
They are computed from their binary descriptions, so the bound $L$ of the lemma is obtained in time polynomial in the encoding length.
An algorithm that evaluates explicit integers of $L$ bits still pays for the numerical size of $L$.
The lemma gives a way to reject a claimed height bound that the syntax does not support.
It gives no bound polynomial in $\log D_{\mathrm{out}}$ on the cost of integer evaluation.

\subsection{Tensor networks and two imported contraction algorithms}\label{sec:src:5.2}

The sum of squares of a coefficient array will be written as a sum of contractions of small tensor networks.
This subsection says what a network and its contraction are, and states the results on fast contraction that we take from other manuscripts.

A tensor network is a graph in which every edge carries an index and every vertex carries an array.
The index of an edge runs over a finite set of labels.
The array at a vertex has one entry for each way of labelling the edges at that vertex.
A labelling of all edges selects one entry at every vertex, and the weight of the labelling is the product of the selected entries.
The contraction of the network, also called its value, is the sum of the weights of all labellings.
For example, two vertices joined by one edge with labels in $[n]$ carry two vectors $a$ and $b$, and the contraction is $\sum_{i\in[n]}a_ib_i$.
The sum $\sum_{u\in[m]^d}F[u]^2$ is the contraction of a network with two vertices, each carrying the coefficient array of $F$, joined by $d$ edges with labels in $[m]$.
Contracting that network directly requires the whole array of $F$.
Our networks will have more vertices, and each vertex will carry a smaller array.
These arrays are not written down either: an entry is computed from a circuit when it is needed.
Both imported algorithms allow this, and the time to compute an entry appears in their cost or in their hypotheses.

We use two distinct results.
The first accepts signed integer entries; the bit bound on the entries and the time of the procedure that supplies them are both counted in its cost.
The second caps the precision at a constant times the number of wires, but it runs in polynomial space.
Confusing the two would lose either the exponent of \cref{src:5.9}, which depends on the degree, or the space bound of \cref{src:5.11}.

The first result is stated for networks in the following form.
There are $g$ vertices.
Each vertex $v$ has a set of settings, which are bit strings of length at most $P$, and an integer local weight $W_v(z)$ for each of its settings $z$.
Each pair of distinct vertices $v,w$ has a pair interaction $\Psi_{vw}(z,z')$, a number that depends on a setting $z$ of $v$ and a setting $z'$ of $w$.
The value of the network is the sum, over all ways of choosing one setting $z_v$ at every vertex, of the product of the local weights and the pair interactions:
\[
  \sum_{(z_v)_v}\ \prod_{v}W_v(z_v)\prod_{v<w}\Psi_{vw}(z_v,z_w).
\]
This is a tensor network in the sense above when the setting of a vertex lists the labels of its edges, and the interaction of two vertices is one if their settings agree on the edges they share and zero otherwise.
That is how we will use it.
The weights and interactions are not given as tables.
There are procedures that decide whether a bit string is a setting of a given vertex and that return local values, and $\tau$ bounds their running time; the theorem refers to them as membership and local values.
Each interaction has to factor through a number $c_{vw}$ of auxiliary bits, and the sum of these numbers enters the cost.

\begin{theorem}[{\cite[Definition~2, Lemma~8(i), Theorems~A(a,b) and~B]{Claude26}}]\label{src:5.2}
A network on $g$ vertices has settings of at most $P$ bits at each vertex $v$, integer local weights $W_v$, and pair interactions $\Psi_{vw}$ with factorizations
\[
  \Psi_{vw}(z,z')=\sum_{\theta\in\{0,1\}^{c_{vw}}}F_{vw}(z,\theta)\,F_{wv}(z',\theta).
\]
All weights have magnitude less than $2^B$, the bound $\sum_{w\ne v}c_{vw}\le P$ holds at every vertex $v$, and membership and local values are accessible in time $\tau$.
Let $U=2\sum_{v<w}c_{vw}$.
The network value is the sum over settings of the product of the local and pair weights.

There is an explicit increasing sequence $K_j$ with $K_{j+1}\le K_j^{10}$, and there are numbers $e_j=O((\log K_j)^{-1/2})$, for which the following holds.
Let $K=K_j$ and $g=3K^8$, and put
\[
  \ell=\left\lceil\frac{U+gP/K}{K^2}\right\rceil,\qquad B'=\ceil{2gP/K}+g^2B .
\]
Then, with absolute constants $C_0,C_1$, the operation count for the network value is at most
\begin{equation}\label{eq:src:5.1}
  \Bigl(K^g+\tau\,2^{e_jK^2\ell+2gP/K}\,\bigl(K(\ell+B')\bigr)^{C_0K^2}\Bigr)\,\bigl(g(P+B)\bigr)^{C_1}.
\end{equation}
Bit costs follow the accounting of the bit model of \cite{Claude26}, with its fixed polynomial overhead.
\end{theorem}

The statement follows \cite{Claude26}; it combines Definition~2, Lemma~8(i) and Theorems~A(a,b) and~B of that manuscript.
The cost $\tau$ of the local procedures cannot be deleted from the bound.
The sequence $K_j$ and its computability are those supplied there.
We use case~(i) only, so there is no stronger restriction of the form $c_{vw}\le P/g$.
The recursion behind the bound and its realization on a bit machine remain external proofs.
They are not new results of this paper.

The second result is stated for networks of a more special shape.
The graph is bipartite, and every edge is a Boolean wire, by which we mean an edge whose label is a single bit.
An index with at most $2^q$ labels is represented by $q$ parallel wires.
A vertex with $k$ wires has $2^k$ local entries, one for each assignment of bits to its wires.
The maximum degree of the network is the largest number of wires at a vertex.
The entries lie in a finite ring, and the contraction is computed in that ring.
We write $\mathcal{L}$ for the length of the description of the network.

\begin{theorem}[{\cite[Theorem~D.1]{OpenAI26}}]\label{src:5.3}
Fix constants $C,A,b>0$.
A bipartite network with at most $Cs$ Boolean wires, polynomially many vertices, maximum degree at most $\ceil{s^{9/10}}$, and description length $\mathcal{L}$ can be contracted over
\[
  (\Z/2^p\Z)[V]/(V^\ell),\qquad 1\le p,\ell\le Cs,
\]
in $(s+\mathcal{L})^{O(1)}\,2^{O(s/\sqrt{\log s})}$ bit operations and polynomial space, provided its local entries are computed uniformly in $(s+\mathcal{L})^b\,2^{As^{9/10}}$ time and $(s+\mathcal{L})^b$ space.
\end{theorem}

The ring in this theorem has precision $p$ at most $Cs$.
The variant that we will apply replaces the truncated polynomial ring by an extension of $\Z/2^p\Z$ with a larger residue field.
By a monic binary lift of a polynomial over $\F_2$ we mean the monic integer polynomial with coefficients $0$ and $1$ that reduces to it modulo $2$.

\begin{theorem}[{\cite[Theorem~4 and Appendix~A]{WW26}}]\label{src:5.4}
In the setting of \cref{src:5.3}, with Boolean wires, the coefficient ring may instead be
\[
  R=(\Z/2^p\Z)[u]/(q(u)),\qquad p=O(s),\qquad \deg q=O(\log(s+\mathcal{L})),
\]
where $q$ is a monic binary lift of an irreducible polynomial over $\F_2$.
The same time and space bounds apply under the corresponding fixed polynomial bounds on the local entries.
\end{theorem}

The numbering refers to the arXiv version 2611.02560 of \cite{WW26}.
The result derives from the recursion in \cite[Theorem~D.1]{OpenAI26} and enlarges the unramified coefficient ring as a finite free tower.
The ring $R$ is free of rank $\deg q$ as a module over $\Z/2^p\Z$, and $R/2R$ is the field with $2^{\deg q}$ elements.
For the digit interpolation of \cref{src:5.10} it is important that the input ring $\Z/2^p\Z$ embeds in $R$ at every precision $p$.

\subsection{Degree splitting on the shared circuit}\label{sec:src:5.3}

The contraction algorithms need networks with few vertices, each carrying an array whose entries are cheap to evaluate.
A circuit does not come in this form.
Its output is a single gate, and expanding the output into monomials produces far too many terms.
This subsection writes the output as a sum of products in which every factor has small degree and the number of factors is under control.
The decomposition never unfolds the shared graph into a formula.
Each factor is again given by a circuit of comparable size, and the terms of the sum are produced one at a time.

The argument follows degrees through the circuit, so we begin by making every gate homogeneous.
For each gate $v$ and each $j$ with $0\le j\le d$ we introduce a gate that computes the homogeneous part $(f_v)_j$ of degree $j$ of $f_v$.
At a leaf these parts are read off.
At a linear gate they are added or subtracted degree by degree, and at a product $v=u\cdot w$ they follow the ordinary truncated convolution recurrence
\[
  (f_v)_j=\sum_{i=0}^{j}(f_u)_i\,(f_w)_{j-i},\qquad 0\le j\le d .
\]
Components of degree greater than $d$ are never formed.
They cannot influence the lower components, because no operation of the circuit lowers the degree.
This takes $O(sd^2)$ gates for a circuit of $s$ gates.
To the output we add a fresh variable $x_0$, forming
\begin{equation}\label{eq:src:5.2}
  F(x_0,x)=\sum_{j=0}^{d}x_0^{\,d-j}f_j(x).
\end{equation}
Here $f_j$ denotes the homogeneous part of degree $j$ of the output $f$.

Every gate of the resulting circuit carries a degree tag.
The tag is a nonnegative integer.
It is zero at a scalar and one at a variable, the children of a linear gate carry the tag of the gate, and the tags of the two children of a product add up to the tag of the product.
A gate with tag $k$ computes a polynomial that is homogeneous of degree $k$ or is zero.
A component that vanishes for syntactic reasons, such as the part of degree three of a variable, is represented by a leaf that holds zero and carries the required tag; we call such a leaf a tagged zero.
We call a circuit with degree tags homogeneous, and we write $\deg$ for the tag of a gate.
The circuit for $F$ has size polynomial in $S+d$.
Under the promise that the output has degree at most $d$, we have $F=0$ exactly when $f=0$.
The coefficient norm is unchanged, $\norm{F}_1=\norm{f}_1$, because monomials from different components $f_j$ acquire different powers of $x_0$.
The polynomial $F$ is homogeneous of degree $d$ in the $t+1$ variables $x_0,x_1,\dots,x_t$.
A syntactically set-multilinear circuit needs no such preparation: its types play the part of the tags, and the number of groups in a type plays the part of the degree.

The first lemma splits a homogeneous output into products of two factors of comparable degree.
It is the decomposition by heavy gates used in the earlier identity test for low degree \cite{CGGM26}, and the proof makes explicit how it is carried out on a shared graph.

\begin{lemma}\label{src:5.5}
Let $G$ be the output, with tag $k\ge 2$, of a homogeneous circuit of $s$ gates.
Then
\[
  G=\sum_\beta A_\beta B_\beta
\]
has at most $s$ summands, with the two factor degrees adding to $k$ and each lying in $[k/3,2k/3]$.
Each factor is a circuit of $O(s)$ gates that can be constructed in polynomial time for each choice of $\beta$.
In the syntactically set-multilinear case the analogous assertion holds for complementary disjoint types.
Arbitrary sharing and cancellation are permitted.
\end{lemma}

\begin{proof}
The idea is to follow the output towards the leaves for as long as the degree stays large.
The products at which the degree of both children has dropped form a frontier, and the output is a linear combination of the frontier gates.
Each frontier gate is a product of two gates, the larger of which has degree between $k/3$ and $2k/3$.

Only the gates on which the output depends matter, and we restrict attention to them.
A tag does not decrease from a gate to a gate that uses it, so every degree there is at most $k$.
Call a gate heavy when its tag exceeds $2k/3$.
The output is heavy.
A heavy gate is of one of four kinds.
\begin{enumerate}[label=(\alph*)]
\item A heavy product of two children that are not heavy.
We call it a frontier gate.
\item Any other heavy product.
It has exactly one heavy child, since two heavy children would have total degree greater than $4k/3>k$.
We call its other child the light sibling.
\item A heavy linear gate.
Its children carry its tag, so it combines heavy children.
\item A heavy leaf.
Its tag is greater than $2k/3\ge 4/3$, so it is neither a scalar nor a variable.
No nonzero heavy leaf exists: the leaf is a tagged zero and contributes zero.
\end{enumerate}
Replace each frontier gate $\beta$ by an independent symbol $Y_\beta$.
Going through the heavy gates in topological order, we see that each of them now computes a polynomial that is linear and homogeneous in the symbols $Y_\beta$, with coefficients that are polynomials in the original variables.
Indeed this holds for a symbol and for zero, it is preserved by sums and differences, and at a product of kind~(b) the heavy child is multiplied by its light sibling, which does not involve the symbols.
Hence the resulting heavy circuit is linear in the symbols $Y_\beta$, and its output is
\[
  \sum_\beta Y_\beta H_\beta
\]
for certain polynomials $H_\beta$.
Substituting for every $Y_\beta$ the polynomial of the gate $\beta$ gives back $G$.

Fix a frontier gate $\beta$.
One pass over the heavy gates in topological order computes the coefficient of $Y_\beta$ at each of them.
Put one at the chosen frontier gate and zero at the others.
At a heavy linear gate add or subtract the coefficients of the two children.
At a heavy product that is not a frontier gate multiply the coefficient of the heavy child by the original light sibling.
The coefficient at the output is $H_\beta$.
This is one pass over the shared graph, with one new gate for each heavy gate; it is not a formula expansion.

The new gates need tags.
Say that a heavy gate is reachable if it depends on $\beta$.
The light sibling at a product of kind~(b) does not depend on $\beta$, because its tag is smaller than that of $\beta$.
So such a product is reachable only if its heavy child is, and its coefficient is the coefficient of the heavy child times the light sibling.
By induction the coefficient at a reachable gate is homogeneous, and its degree tag is the degree of the gate minus $\deg\beta$.
The coefficient at a gate that is not reachable is zero, and wherever a reachable gate uses such a coefficient we replace it by a tagged zero.

Let $A_\beta$ be the larger child of $\beta$ and $C_\beta$ the other.
Substitute $Y_\beta=A_\beta C_\beta$ and set $B_\beta=C_\beta H_\beta$, so that $G=\sum_\beta A_\beta B_\beta$.
The gate $A_\beta$ is not heavy, so its degree is at most $2k/3$.
It is the larger of two children whose degrees add up to more than $2k/3$, so its degree is greater than $k/3$.
The complement $B_\beta$ has degree $k-\deg A_\beta$, which lies in the same interval.
Each selected pair $A_\beta,B_\beta$ uses $O(s)$ new gates.
There are at most $s$ frontier gates.

For typed circuits the same pass replaces degree subtraction by type difference.
Let $T$ be the type of the output and $k$ the number of its groups, and call a gate heavy when its type has more than $2k/3$ groups.
Types can only grow from a gate to a gate that uses it.
So every reachable heavy gate has a type that contains the type of the frontier gate $\beta$, and its coefficient receives the difference of the two types.
Every product retained in the pass has children of disjoint types, since the type of the light sibling is disjoint from that of the heavy child.
Thus $H_\beta$ has type $T$ minus the type of $\beta$, and the types of the two factors $A_\beta$ and $B_\beta=C_\beta H_\beta$ partition the output type.
\end{proof}

Applying \cref{src:5.5} again to the factors, and then to their factors, brings every factor down to a chosen degree $h$.
A term of the resulting expansion has at most $3d/h$ factors, and these factors will be the vertices of our networks.
The next lemma counts the terms and bounds the size of the factors.
The terms are not stored.
They are generated one after another, and we say that they are streamed.

\begin{lemma}\label{src:5.6}
Let $1\le h<d$, and let $F$ be the output, with tag $d$, of a circuit with degree tags whose numerical size is bounded polynomially in $S+d$.
Then $F$ can be represented as
\begin{equation}\label{eq:src:5.3}
  F=\sum_{\tau\in\mathcal{T}}\ \prod_{i=1}^{r_\tau}F_{\tau i},\qquad 1\le\deg F_{\tau i}\le h,\quad \sum_i\deg F_{\tau i}=d,\quad r_\tau\le 3d/h .
\end{equation}
The number of terms and their streamed generation time are $(S+d)^{O(d/h)}$.
Each individual factor has size $S d^{O(1)}$, using the polynomial homogenization overhead in $S+d$.
One term at a time may be generated in polynomial space in the numerical parameters.
For typed input the factor types of every term partition the output type.
\end{lemma}

\begin{proof}
Apply \cref{src:5.5} to $F$, and then repeatedly to a factor whose tag exceeds $h$, until no such factor is left.
The lemma applies, because a tag that exceeds $h\ge 1$ is at least $2$.
At an application we do not distribute the sum over $\beta$.
We choose one $\beta$, and a term $\tau$ is the list of all choices made, so that the sum is distributed only as a stream of choices.
The choices that lead to one term form a binary tree, which we call the split tree.
Its root is $F$, an internal node is a factor that was split, with its two factors as children, and its leaves are the terminal factors $F_{\tau i}$.

A path of splits has length $O(\log d)$, since each child has at most $2/3$ of the degree of its parent and a factor is split only while its degree exceeds $h\ge 1$.
By \cref{src:5.5} the circuit of a factor is larger than the circuit of its parent by at most a fixed constant factor.
A particular factor circuit therefore grows only by a fixed constant at each level, and after $O(\log d)$ levels its size is at most $d^{O(1)}$ times the size of the circuit for $F$.
This is the bound $Sd^{O(1)}$ of the statement, and it is polynomial in $S+d$.

A terminal factor has degree at most $h$.
The root is split because $h<d$, so a terminal factor is a child of a split with degree greater than $h$.
Its degree is therefore at least $h/3$ and is positive, hence at least $1$.
In every split the two degrees add up to the degree of the parent, so the degrees of the terminal factors of a term sum to $d$.
This gives the bound $3d/h$ on the number of factors.

A binary split tree with this many leaves has fewer internal nodes than leaves.
At each internal node the choice is that of one frontier gate in a circuit of size polynomial in $S+d$.
These choices determine the shape of the tree, since the tags decide which factors are split again.
The number of choices of shapes and gates, and the total number of partial enumeration states, are therefore bounded by $(S+d)^{O(d/h)}$.
A depth-first iterator holds the descriptions of the current factors, not the full expansion, and uses polynomial space.
Factors that are zero as polynomials cause no problem: the bounds are on their tags, not on the monomials that occur in them.
The argument for types is identical and uses the typed form of \cref{src:5.5}.
Each split partitions the type of its parent, so the factor types of a term partition the output type.
\end{proof}

\subsection{A positive integer norm}\label{sec:src:5.4}

With $F$ written as a sum of products, a quadratic expression in the coefficients of $F$ becomes a double sum over pairs of terms.
This subsection chooses the quadratic expression so that the contribution of a pair of terms is the contraction of a network whose vertices are the factors of the two terms.
For typed circuits the sum of the squares of the coefficients has this property.
In a general homogeneous circuit a variable can occur in several factors of a term, and the sum of squares no longer splits along the factors.
We replace it by a weighted sum of squares that can again be computed from contractions over the factors.

For typed circuits the natural norm is
\[
  N_{\mathrm{sm}}(F)=\sum_{u\in[m]^d}F[u]^2 .
\]
It vanishes only for $F=0$, and it is at most $\norm{F}_1^2$.
Take two product terms of \eqref{eq:src:5.3}, say $\prod_iF_{\tau i}$ and $\prod_jF_{\tau' j}$, and write $T_{\tau i}$ and $T_{\tau' j}$ for the types of their factors.
The factors of one term may use a different partition of the groups from those of the other.
The types of the factors of a term partition $[d]$, so the coefficient of a term at $u$ is the product of the coefficients of its factors at the restrictions of $u$.
The contribution of the pair of terms to $N_{\mathrm{sm}}(F)$ is therefore
\begin{equation}\label{eq:S09:pair}
  \sum_{u\in[m]^d}\ \prod_iF_{\tau i}\bigl[u|_{T_{\tau i}}\bigr]\ \prod_jF_{\tau' j}\bigl[u|_{T_{\tau' j}}\bigr],
\end{equation}
and $N_{\mathrm{sm}}(F)$ is the sum of these contributions over all ordered pairs $(\tau,\tau')$.
To read \eqref{eq:S09:pair} as a network, put a vertex at each factor, and connect the two occurrences of every group by one index edge.
The edge of a group $c$ joins the factor of the first term whose type contains $c$ to the factor of the second term whose type contains $c$, and its label is $u_c$.
The contraction of this network is the pair contribution.
An edge label needs $q=\ceil{\log(2m)}$ Boolean bits.
A local coefficient $G[w]$ of a factor $G$ of type $I$ can be evaluated by selecting the indicated variable of every group and setting the other variables to zero: substitute $1$ for the variables $x_{i,w_i}$ with $i\in I$ and $0$ for all others.
We call this the selector substitution.
It only evaluates the supplied circuit of the factor.
The dense coefficient array of a factor is not a free input.

For general homogeneous circuits, repeated variables require a different construction.
We work with ordered slots in place of monomial indices.
A monomial of degree $k$ in $a$ variables can be written as $x_{i_1}\cdots x_{i_k}$ for a list $(i_1,\dots,i_k)$ of indices in $[a]$, and we call the $k$ positions of the list slots.
Several lists give the same monomial.
The multiplicity vector $\alpha$ of a list counts how often each index occurs, so that $\alpha_i$ is the number of slots $j$ with $i_j=i$ and the monomial is $x^\alpha$.
The next lemma attaches to a polynomial $p$ an array $U_p$ indexed by lists.
The array is symmetric in the slots, and each of its entries is a coefficient of $p$ times a known positive integer.
We call $U_p$ the polarization of $p$.
In the statement $y_1,\dots,y_k$ are new variables, one for each slot, $e_i$ is the $i$th unit vector, and $[y_1\cdots y_k]$ takes the coefficient of the monomial $y_1\cdots y_k$.
Thus $p\bigl(\sum_jy_je_{i_j}\bigr)$ is the value of $p$ at the point whose $i$th coordinate is the sum of the $y_j$ with $i_j=i$.
We write $p_\alpha$ for the coefficient of $x^\alpha$ in $p$.

\begin{lemma}\label{src:5.7}
For a homogeneous integer polynomial $p$ of degree $k$, in $a$ variables, set
\[
  U_p(i_1,\dots,i_k)=[y_1\cdots y_k]\;p\Bigl(\sum_{j=1}^{k}y_je_{i_j}\Bigr).
\]
\begin{enumerate}[label=(\roman*)]
\item If $\alpha$ is the multiplicity vector of the tuple $(i_1,\dots,i_k)$, then $U_p(i_1,\dots,i_k)=\alpha!\,p_\alpha$, where $\alpha!=\prod_i\alpha_i!$.
\item An entry may be evaluated by
\begin{equation}\label{eq:src:5.4}
  U_p(i_1,\dots,i_k)=\sum_{J\subseteq[k]}(-1)^{k-\abs{J}}\;p\Bigl(\sum_{j\in J}e_{i_j}\Bigr).
\end{equation}
\item For homogeneous $F$ of degree $d$,
\begin{equation}\label{eq:src:5.5}
  N_{\mathrm{pol}}(F)=\sum_{u\in[a]^d}U_F(u)^2=d!\sum_{\abs{\alpha}=d}\alpha!\,F_\alpha^2 .
\end{equation}
It vanishes if and only if $F=0$.
\item If $\norm{F}_1\le 2^L$, then $N_{\mathrm{pol}}(F)$ is smaller than $2^B$ for
\[
  B=2L+2d\ceil{\log(d+1)}+3 .
\]
\end{enumerate}
\end{lemma}

For example, $p=x_1x_2$ has $U_p(1,2)=U_p(2,1)=1$ and $U_p(1,1)=U_p(2,2)=0$, while $p=x_1^2$ has $U_p(1,1)=[y_1y_2]\,(y_1+y_2)^2=2$.
We call $N_{\mathrm{pol}}$ the polarized norm.

\begin{proof}
(i) Let $\sigma_i$ be the sum of the slot variables $y_j$ with $i_j=i$; it has $\alpha_i$ summands, and different $\sigma_i$ involve different slot variables.
The substitution turns a monomial $x^\beta$ of $p$ into $\prod_i\sigma_i^{\beta_i}$.
In extracting the coefficient that is multilinear in the slots, only the monomial with multiplicities $\alpha$ can contribute.
Indeed, the monomial $y_1\cdots y_k$ contains each of the $\alpha_i$ variables of $\sigma_i$ once, and these variables occur in the factor $\sigma_i^{\beta_i}$ only, which forces $\beta_i=\alpha_i$ for every $i$.
In $\sigma_i^{\alpha_i}$ the $\alpha_i$ occurrences of the index $i$ can be assigned to its distinct slots in $\alpha_i!$ ways, so the product of the slot variables of $\sigma_i$ has coefficient $\alpha_i!$.
This gives the first formula.

(ii) Put $g(y)=p\bigl(\sum_jy_je_{i_j}\bigr)$, a homogeneous polynomial of degree $k$ in $y_1,\dots,y_k$.
For $J\subseteq[k]$ let $y^{J}$ be the assignment with $y_j=1$ for $j\in J$ and $y_j=0$ otherwise, so that $g(y^{J})=p\bigl(\sum_{j\in J}e_{i_j}\bigr)$.
A monomial of $g$ takes the value $1$ at $y^{J}$ if all its variables have their slots in $J$, and the value $0$ otherwise.
Its contribution to the right side of \eqref{eq:src:5.4} is therefore its coefficient times the sum of $(-1)^{k-\abs{J}}$ over the sets $J$ that contain its slots.
This alternating sum is zero when the monomial misses a slot, and it is one when the monomial involves all $k$ slots.
So inclusion and exclusion over the assignments $y_j\in\{0,1\}$ kills every term that misses a slot.
Since the total degree is $k$, the surviving term is the squarefree slot monomial $y_1\cdots y_k$.
This proves \eqref{eq:src:5.4}, even when some variable indices coincide.

(iii) There are $d!/\alpha!$ ordered tuples with multiplicity vector $\alpha$.
By~(i) each of them contributes $(\alpha!\,F_\alpha)^2$ to the sum, and
\[
  \sum_{u\in[a]^d}U_F(u)^2=\sum_{\abs{\alpha}=d}\frac{d!}{\alpha!}\,(\alpha!\,F_\alpha)^2=d!\sum_{\abs{\alpha}=d}\alpha!\,F_\alpha^2 ,
\]
which is \eqref{eq:src:5.5}.
All terms are nonnegative integers with positive weights, so positivity over $\Z$ gives the zero test.

(iv) Since $\alpha!\le d!$ and $\sum_\alpha F_\alpha^2\le\norm{F}_1^2$, the norm is bounded by $(d!)^2\norm{F}_1^2$.
With $d!\le(d+1)^d\le 2^{d\ceil{\log(d+1)}}$ this is at most $2^{2L+2d\ceil{\log(d+1)}}$, so the indicated precision suffices.

We also need the cost of an entry.
Evaluate each term of \eqref{eq:src:5.4} modulo $2^B$.
The point $\sum_{j\in J}e_{i_j}$ is a sparse assignment, which lists at most $k$ indices together with their integer multiplicities.
For a polynomial $p$ given by a circuit this requires $2^k\poly(S,d,B,\log(2a))$ time and polynomial space.
No bound on the height of intermediate integers is required, because all arithmetic is modular.
\end{proof}

The polarization is linear in the polynomial.
For $F=\sum_\tau P_\tau$ as in \eqref{eq:src:5.3}, with $P_\tau$ the product term of index $\tau$, the polarized norm is therefore the sum over ordered pairs of terms of the inner products $\sum_uU_{P_\tau}(u)\,U_{P_{\tau'}}(u)$.
The polarization of a product does not factor along the factors of the product, because the $d$ slots can be distributed among the factors in many ways.
The next lemma shows that the sum over all distributions, for both terms at once, collapses to a sum over a small set of integer matrices.
A matrix of nonnegative integers with prescribed row and column sums is called a contingency array.

\begin{lemma}\label{src:5.8}
Let $P=\prod_{i=1}^{r}p_i$ and $Q=\prod_{j=1}^{r'}q_j$ be two terms of degree $d$, with positive factor degrees $k_i$ and $\ell_j$ respectively.
For each nonnegative integer matrix $A=(a_{ij})$ with these row and column sums, let $Z_A$ be the contraction that has a vertex for every factor, $a_{ij}$ index edges between $p_i$ and $q_j$, and the local polarization tensors of the factors at the vertices.
Then
\begin{equation}\label{eq:src:5.6}
  \sum_{u\in[a]^d}U_P(u)\,U_Q(u)=\sum_A\frac{d!}{\prod_{ij}a_{ij}!}\;Z_A .
\end{equation}
There are at most $(d+1)^{rr'}$ arrays $A$.
Every contraction uses exactly $d$ index edges.
\end{lemma}

In the network of $Z_A$ every index edge has label set $[a]$.
The vertex of $p_i$ has $\sum_ja_{ij}=k_i$ edges and carries the array $U_{p_i}$, and the vertex of $q_j$ has $\ell_j$ edges and carries $U_{q_j}$.
These arrays are symmetric, so it does not matter in which order the edges at a vertex are matched with its slots.

\begin{proof}
Fix $u\in[a]^d$ and write $x(y)=\sum_{s=1}^{d}y_se_{u_s}$.
By definition $U_P(u)$ is the coefficient of $y_1\cdots y_d$ in $\prod_ip_i(x(y))$, and the factor $p_i(x(y))$ is homogeneous of degree $k_i$ in $y$.
A monomial $y_1\cdots y_d$ of the product arises by choosing in each factor a squarefree monomial $\prod_{s\in C_i}y_s$, where the sets $C_i$ are disjoint, have $\abs{C_i}=k_i$ and together contain all $d$ slots.
The coefficient of $\prod_{s\in C_i}y_s$ in $p_i(x(y))$ does not change when the other slot variables are set to zero, so it is the entry of $U_{p_i}$ at the indices $u_s$ with $s\in C_i$, which we write $U_{p_i}(u|_{C_i})$.
Expanding the definition for $P$ thus amounts to distributing its $d$ slots into an ordered partition $(C_i)$ with $\abs{C_i}=k_i$:
\[
  U_P(u)=\sum_{(C_i)}\ \prod_{i=1}^{r}U_{p_i}(u|_{C_i}).
\]
For $Q$ we distribute the slots into an ordered partition $(D_j)$ with $\abs{D_j}=\ell_j$ in the same way.
Hence
\[
  \sum_{u\in[a]^d}U_P(u)\,U_Q(u)=\sum_{(C_i),(D_j)}\ \sum_{u\in[a]^d}\ \prod_{i}U_{p_i}(u|_{C_i})\prod_{j}U_{q_j}(u|_{D_j}).
\]

Fix the two partitions.
The inner sum over $u$ is the contraction of a network with a vertex for every factor and one index edge for every slot $s$, which joins the factor $p_i$ with $s\in C_i$ to the factor $q_j$ with $s\in D_j$.
The number of edges between $p_i$ and $q_j$ is $a_{ij}=\abs{C_i\cap D_j}$, and the matrix $(a_{ij})$ has row sums $k_i$ and column sums $\ell_j$.
If a second pair of partitions has the same matrix, some permutation of the slots carries the first pair to the second.
In the inner sum, permuting all slots leaves the domain $[a]^d$ unchanged, and the local tensors are symmetric.
So the contributions of two such pairs of partitions depend only on the numbers $a_{ij}$, and the common contraction is $Z_A$.

It remains to count the pairs of partitions with a fixed contingency array $A$.
The first partition has $d!/\prod_ik_i!$ choices.
For each first partition the pieces of its blocks that go to the blocks of the second partition can be chosen in $\prod_ik_i!/\prod_{ij}a_{ij}!$ ways.
The product of these two numbers is the integer multiplier $d!/\prod_{ij}a_{ij}!$ in \eqref{eq:src:5.6}.
The crude count of arrays follows from $0\le a_{ij}\le d$, and the number of index edges of a contraction is $\sum_{ij}a_{ij}=d$.
These combinatorial integers are computed before modular reduction.
In particular no factorial is inverted modulo an even modulus.
\end{proof}

The identities \eqref{eq:src:5.5} and \eqref{eq:src:5.6} solve different problems.
The first makes the vanishing test positive.
The second removes the enumeration of two slot partitions, which would be fatal for the running time.
Neither assumes that the variable sets of the factors are disjoint.

\subsection{The identity test}\label{sec:src:5.5}

The splitting of \cref{src:5.6}, the norms of \cref{sec:src:5.4} and the contraction algorithm of \cref{src:5.2} combine into an identity test.
The one free choice is the degree $h$ of the pieces.
Small pieces are cheap to evaluate, but they lead to networks with many vertices and to an expansion with many terms.
The choice made below gives networks with at most $3d^{1/4}$ vertices.
The theorem bounds the running time by $2$ to a power of order $d\log(2t)/\sqrt{\log(2d)}$, times a factor whose exponent $d^{1/4}$ is of lower order in $d$.

\begin{headline}
\begin{theorem}\label{src:5.9}
In the model of \cref{src:5.1:def1}, with its promised bounds on the degree and the height, there is a uniform deterministic algorithm that decides whether $f=0$ in bit time
\begin{equation}\label{eq:src:5.7}
  (S+d+L+\log(2t))^{O(d^{1/4})}\,2^{O\left(d\log(2t)/\sqrt{\log(2d)}\right)} .
\end{equation}
For syntactically set-multilinear input with $d$ groups of alphabet size at most $m$, replace $t$ by $m$.
This is white-box integer polynomial identity testing; no bound on the depth of the circuit or on the height of intermediate coefficients is needed, given the valid promises.
\end{theorem}
\end{headline}

\begin{proof}
The proof is a reduction to \cref{src:5.2}.
We expand the polynomial into terms with few factors by \cref{src:5.6}.
The norm is a sum over pairs of terms.
In the typed case a pair contributes the value of one network, and in the general case it contributes a combination of the values of one network for each contingency array.
Every network has at most $g$ vertices, and its index edges carry $dq$ bits in total, where $q$ is the number of bits of one index.
For such a network the exponent in \eqref{eq:src:5.1} is about $e_j\,dq$, and $e_j$ decreases like $1/\sqrt{\log K}$.
We let $K$ grow as a small power of $d$, and check that all other costs have exponents of lower order.

Step 1: the parameters.
A general circuit is homogenized as in \eqref{eq:src:5.2}, so that $F$ is homogeneous of degree $d$ in $a=t+1$ variables; a typed circuit is used as it stands.
Let $K$ be the largest attainable parameter $K_j\le d^{1/32}$ from \cref{src:5.2}, that is, the largest member of the sequence that does not exceed $d^{1/32}$.
It exists for all sufficiently large $d$.
The next member of the sequence exceeds $d^{1/32}$ and is at most $K^{10}$, so the growth condition gives
\[
  d^{1/320}<K\le d^{1/32},\qquad 3d^{1/40}<g=3K^8\le 3d^{1/4}.
\]
Use $h=\ceil{6d/g}$ in \cref{src:5.6}, so $h<d$ once $d$ is large enough.

Step 2: the networks.
A term has at most $3d/h$ factors, so a pair of terms has at most $6d/h\le g$ vertices, and we pad with isolated vertices of weight one to reach $g$ vertices.
In the typed case use the pair contraction \eqref{eq:S09:pair}.
In the general case the pair contributes $\sum_uU_P(u)U_Q(u)$ for its two terms $P$ and $Q$, and we use the individual contractions $Z_A$ of \cref{src:5.8}.
Each index is encoded on $q=\ceil{\log(2a)}$ bits, or on $\ceil{\log(2m)}$ bits in the typed case, with invalid strings assigned zero.
A setting of a vertex lists one index for each index edge of the vertex.
A factor has degree at most $h$ and therefore at most $h$ index edges, so its settings have at most $hq$ bits.
A pair interaction equates the common edge labels of two vertices: it is one if the two settings carry the same indices on the edges between the two vertices, and zero otherwise.
Write $x$ and $y$ for the concatenations of these labels in the two settings.
The factorization of the interaction through their concatenation is the identity
\[
  [x=y]=\sum_z\,[x=z]\,[y=z],
\]
where $z$ runs over the bit strings of the same length and a bracket is one when the equality inside holds and zero otherwise.
All its entries are zero or one.
The number $c_{vw}$ is thus $q$ times the number of edges between $v$ and $w$.
Summing over $w$ gives at most $hq$ at every vertex, and summing over all pairs gives $dq$, because a contraction has $d$ index edges.
With $gh\le 6d+g$ this shows
\[
  P=hq,\qquad U=2dq,\qquad gP=O(dq).
\]
The vertex weights are the canonical integer residues modulo $2^B$ of the local coefficients in the typed case, and of the polarization values in the general case, with $B$ as in \cref{src:5.7}.
They satisfy the magnitude bound of \cref{src:5.2}.
A local coefficient is evaluated by the selector substitution in polynomial time, and the local evaluation cost from \cref{src:5.7} is at most $2^{O(h)}\poly(S,d,B,q)$.

Step 3: the cost of one contraction.
Since $K>d^{1/320}$, we have $e_j=O(1/\sqrt{\log d})$ for this parameter choice.
By the definition of $\ell$ we have $K^2\ell\le U+gP/K+K^2$, so the exponential term in \eqref{eq:src:5.1} has logarithm
\[
  e_jK^2\ell+2gP/K\le O\bigl(dq/\sqrt{\log d}\bigr)+O\bigl(dq/K+K^2\bigr)=O\bigl(dq/\sqrt{\log d}\bigr).
\]
The last step uses $K^2\le d^{1/16}$ and $dq/K<dq\,d^{-1/320}$.
The grouping term $K^g$ and the remaining factors of the imported formula contribute logarithm
\[
  O\bigl(d^{1/4}\log(S+d+L+q)\bigr),
\]
including the multiplicative polynomial operation overhead.
Indeed $\log K^g=g\log K=O(d^{1/4}\log d)$, the numbers $\ell$, $B'$, $P$ and $B$ are bounded by polynomials in $d$, $q$ and $L$, and the exponent $C_0K^2$ is at most $C_0d^{1/16}$.
The local cost $2^{O(h)}$ adds $O(d^{39/40})$ to the logarithm, since $h\le 2d^{39/40}+1$, and this is $o(d/\sqrt{\log d})$.

Step 4: the number of contractions.
Term pairs number $(S+d)^{O(d/h)}=(S+d)^{O(g)}$, and the logarithm of this count is $O(d^{1/4}\log(S+d))$.
In the general case each term has at most $g/2$ factors, so by \cref{src:5.8} a pair has at most $(d+1)^{g^2/4}$ contingency arrays.
They add at most $O(g^2\log(d+1))=O(d^{1/2}\log d)$ to the logarithm, again $o(d/\sqrt{\log d})$.
The integer multiplicities of the arrays use $O(d\log d)$ bits.

Step 5: recovery of the norm.
The integer contractions are performed on the residue entries, and their results and multiplicities are accumulated modulo $2^B$.
Products and sums commute with this reduction, so the accumulated value is the residue of the norm modulo $2^B$.
The final representative is the entire nonnegative norm, because the norm is smaller than the modulus; this is \cref{src:5.7} in the general case and the bound $N_{\mathrm{sm}}(F)\le 2^{2L}$ in the typed case.
Test it for zero.

Step 6: the total.
Adding the logarithms of Steps~3 and~4 gives
\[
  O\bigl(d^{1/4}\log(S+d+L+q)\bigr)+O\bigl(dq/\sqrt{\log d}\bigr),
\]
and $q=O(\log(2t))$, or $O(\log(2m))$ in the typed case.
All the estimates above for large degree therefore give \eqref{eq:src:5.7}.
There remains the fixed finite range of degrees below the initial admissible parameter, in which no member of the sequence is available or $h<d$ fails.
There we use ordinary dense monomial computation with bounded residues: the coefficients of all monomials of degree at most $d$ are computed gate by gate modulo $2^{L+2}$, and the output is zero if and only if all its residues vanish.
For bounded $d$ the number $(t+1)^d$ of monomials is of the form $2^{O(d\log(2t)/\sqrt{\log(2d)})}$, so this cost is absorbed in the absolute constants.
The sequence selection is uniform by the explicit sequence of the imported theorem.
This completes the reduction.
\end{proof}

\begin{remark}\label{src:5.5:rem1}
The exponent of \eqref{eq:src:5.7} should be compared with the size of the coefficient array.
Let $d\to\infty$ with $d\le t^{1-\varepsilon_0}$ for a fixed $\varepsilon_0>0$, and let the size and the height be bounded by fixed polynomials in $d$ and $t$.
Then the logarithm of \eqref{eq:src:5.7} is $o(d\log t)$, whereas the number of monomials of degree at most $d$ has logarithm $\Theta(d\log t)$.
For $d=\Theta(\log t)$ the main exponent is $O(\log^2t/\sqrt{\log\log t})$.
This is not an assertion of general polynomial time PIT.
In the regime where $d$ is comparable to $t$, the representation by ordered slots can be more costly than enumerating the smaller space of multiset coefficients.
The earlier integer identity test of \cite{CGGM26} applies to syntactically set-multilinear circuits of size $s$ that compute polynomials of degree $d$ in $t$ variables, and it runs in time $s^{O(1)}t^{5d/6}$.
It already uses positive contractions and a balanced split.
The contribution here is the gain that depends on the degree: the exponent carried by the number of variables falls from $5d/6$ to $O(d/\sqrt{\log(2d)})$ in \eqref{eq:src:5.7}, and to $\varepsilon d$ for every fixed $\varepsilon>0$ in \cref{src:5.17}.
The price is the dependence on the imported contraction theorems and, in \eqref{eq:src:5.7}, the exponent $O(d^{1/4})$ on the size.
The comparison is made in the model that counts the degree and the height in the cost.
It does not assert a general polynomial time identity test.
\end{remark}

\subsection{Polynomial space at polynomial numerical parameters}\label{sec:src:5.6}

\Cref{src:5.9} makes no statement about space.
The contraction algorithm of \cref{src:5.3,src:5.4} runs in polynomial space, and this subsection uses it to carry out the identity test in polynomial space when $S$, $L$ and $t$ are polynomial in $d$.
There is one obstacle.
The precision restriction in \cref{src:5.4} is real: the ring there has $p=O(s)$ bits of precision, where $s$ is the number of wires.
Our entries are residues modulo $2^B$, and $B$ is polynomial in the number of wires but in general not linear.
The restriction cannot be met by simply claiming that entries of polynomially many bits have linearly many bits.
We repair this mismatch with digit interpolation.

Digit interpolation works as follows.
An integer of at most $B$ bits is, up to its sign, the value at $Y=2$ of a polynomial $D(Y)$ whose coefficients are its binary digits.
If every entry of a network is replaced by its digit polynomial, the contraction becomes a polynomial $Z(Y)$ with integer coefficients, and the number we want is $Z(2)$.
The coefficients of $Z$ are small because the digits are, and they fit into linear precision.
We compute $Z$ at sufficiently many points of the ring $R$ of \cref{src:5.4} and interpolate.

\begin{lemma}\label{src:5.10}
Consider a bipartite network with Boolean wires that has $M$ edges, $v$ vertices, and integer local entries of magnitude less than $2^B$.
Suppose that $B$ and the description length $\mathcal{L}$ of the network are polynomial in $M$, that $v\log(B+1)=O(M)$, and that the other hypotheses of \cref{src:5.4} hold for the size parameter $s=M$.
Then its exact integer contraction is obtainable in
\[
  2^{O\left(M/\sqrt{\log(2M)}\right)}\,\poly(M+\mathcal{L})
\]
time and polynomial space, with polynomial numerical overhead for the entry procedures.
\end{lemma}

\begin{proof}
Step 1: digit polynomials.
For each local entry $w$, let $D_w(Y)$ be its signed binary digit polynomial.
If $\abs{w}=\sum_{i<B}b_i2^i$ with digits $b_i\in\{0,1\}$, then $D_w(Y)$ is $\sum_{i<B}b_iY^i$ taken with the sign of $w$.
Its coefficients are $0$, $1$, $-1$, its degree is less than $B$, and $D_w(2)=w$.
Use these polynomials as the entries and denote the contraction by $Z(Y)$.
It has integer coefficients, and $Z(2)$ is the contraction of the original network.
Its degree is at most $v(B-1)$, because the weight of a wire assignment is a product of $v$ entries.
Each coefficient of $Z$ has magnitude at most $2^MB^v$, because the contraction has $2^M$ wire assignments and at most $B^v$ choices of digits in a product.
Take
\[
  p=M+v\ceil{\log(B+1)}+3=O(M).
\]
Then $2^p\ge 8\cdot 2^M(B+1)^v$, which is more than twice the bound on the coefficients, so the signed coefficients can be recovered exactly from their residues modulo $2^p$.

Step 2: the ring and the points.
Choose $e=O(\log(M+\mathcal{L}))$ such that $2^e>v(B-1)$, and a monic binary lift $q(u)$ of an irreducible polynomial of degree $e$ over $\F_2$.
A deterministic exhaustive search with irreducibility tests costs polynomial time at this logarithmic extension degree.
In $R=(\Z/2^p\Z)[u]/(q(u))$ choose $v(B-1)+1$ elements with pairwise distinct residues in $R/2R=\F_{2^e}$.
Their differences are units: a nonzero residue is invertible modulo two, and the inverse lifts through the nilpotent ideal $(2)$.
Evaluating each $D_w$ at a chosen point is polynomial additional work after $w$ has been obtained.

Step 3: evaluation and interpolation.
Apply \cref{src:5.4} at each chosen point $\rho$, with the local entries $D_w(\rho)\in R$.
The result is the value $Z(\rho)$ in $R$.
The local graph, the edge count, the maximum degree and the time cap are unchanged up to polynomial overhead.
Interpolate $Z$ in $R[Y]$ by the Vandermonde system of the chosen points.
The system is invertible, because its determinant is the product of the differences of the points, and it determines $Z$, because the degree of $Z$ is smaller than the number of points.
The coefficients of the interpolated polynomial lie in the coordinates of the base ring, that is, in the subring $\Z/2^p\Z$ of $R$, as the original $Z$ was an integer polynomial.
They are the residues modulo $2^p$ of the coefficients of $Z$.
Recover the signed integers using the precision bound of Step~1 and evaluate $Z(2)$.

Step 4: resources.
The interpolation degree, the number of calls, and all integer lengths $O(M+vB)$ are polynomial in $M$.
The contractions may be processed sequentially, storing polynomially many coordinates in the extension ring.
With the bounds of \cref{src:5.4} this gives the claimed time and space.
\end{proof}

With the lemma, the reduction in the proof of \cref{src:5.9} can be run on the algorithm of \cref{src:5.4}.
The pieces now have degree about $d^{3/4}$.
This keeps the number of wires at a vertex below the degree bound of \cref{src:5.3}, and it keeps the number of vertices small enough for the hypothesis $v\log(B+1)=O(M)$ of the lemma.

\begin{theorem}\label{src:5.11}
Under the assumptions of \cref{src:5.9}, if $S$, $L$ and $t$ are polynomial in $d$, the decision time is
\[
  2^{O\left(d\log(2t)/\sqrt{\log(2d)}\right)}
\]
and the space is polynomial in $S+d+L+t$.
In the syntactically set-multilinear model the same holds with $m$ in place of $t$, under the analogous polynomial bounds.
\end{theorem}

\begin{proof}
Use the same reduction to pair contractions as in the proof of \cref{src:5.9}, but set $h=\ceil{d^{3/4}}$.
A term then has at most $3d/h\le 3d^{1/4}$ factors.
The network of a pair of terms is bipartite, with the factors of one term on each side, and every index edge is represented by $q$ Boolean wires.
It has $v=O(d^{1/4})$ factor vertices and $M=dq$ Boolean wires, where $q=O(\log d)$ under the hypotheses.
Its maximum degree is at most $hq$, and
\[
  \frac{hq}{(dq)^{9/10}}=O\bigl(d^{-3/20}q^{1/10}\bigr)=o(1),
\]
so the degree condition of \cref{src:5.3} holds with $s=M$ once $d$ is large.
The local entries are evaluated by the finite difference formula \eqref{eq:src:5.4}, and by the selector substitution in the typed case.
Their evaluation time $2^{O(h)}\poly(S,d,L,q)$ fits the bound $2^{O(M^{9/10})}$ allowed in \cref{src:5.3}, and the local space is polynomial.
The required bound $B=O(L+d\log(d+1))$ on the bits of the final residue is polynomial in $M$, with
\[
  v\log(B+1)=O\bigl(d^{1/4}\log d\bigr)=O(M).
\]
\Cref{src:5.10} therefore computes each contraction within the claimed resource bound, since $M/\sqrt{\log(2M)}\le dq/\sqrt{\log(2d)}$ and $q=O(\log(2t))$.
Term pairs add $O(d^{1/4}\log(S+d))$ to the logarithm, and contingency arrays add $O(d^{1/2}\log d)$; both are $o(d/\sqrt{\log d})$ under the polynomial assumptions.
All loops, the accumulation of residues and the generation of factors are streamed, so the storage of the full coefficient array is unnecessary.
The boundedly many exceptional degrees are handled by direct computation.
The statement is in the numerical parameters, not their binary logarithms.
\end{proof}

The theorem has a consequence for circuits without groups of variables.
The syntactic support of a gate is the set of variables that occur as leaves below it.
A circuit is syntactically multilinear if the two children of every product gate have disjoint syntactic supports.
Every gate then computes a multilinear polynomial, whose monomials $x^J=\prod_{j\in J}x_j$ are squarefree.
Such a circuit can be relabelled into a set-multilinear circuit with two variables in each group, and the alphabet size two then replaces the number of variables in the exponent.

\begin{corollary}\label{src:5.12}
An integer syntactically multilinear circuit on $n$ variables with polynomial encoding and a polynomial numerical height bound for the output admits deterministic PIT in $2^{O(n/\sqrt{\log(2n)})}$ time and polynomial space.
\end{corollary}

\begin{proof}
Introduce a second variable $y_i$ for each variable $x_i$.
For a gate with syntactic variable support $I$, relabel each squarefree monomial $x^J$ as $x^J\prod_{i\in I\setminus J}y_i$.
The relabelled polynomial is set-multilinear of type $I$ for the groups $\{x_i,y_i\}$.
The relabelling is carried out gate by gate.
At a linear gate, pad each child by the variables $y_i$ that belong to the union support but are missing from that child; that is, multiply it by their product.
At a product gate the supports are disjoint by syntax, so the relabelling is multiplicative without extra padding.
Constants have empty support.
At the output pad all declared but unused variables.
The construction is a shared graph with only polynomial overhead.
It preserves the coefficient norm and the zero property, because distinct monomials receive distinct labels, and it has exactly $n$ groups $\{x_i,y_i\}$ of alphabet size two.
Apply \cref{src:5.11} with $d=n$ and $m=2$.
\end{proof}

Simply substituting $d=t=n$ into the general theorem does not give this bound; it gives the exponent $O(n\sqrt{\log(2n)})$.
Nor does the relabelling apply at products of overlapping supports, so semantic multilinearity at the output alone is insufficient.

\subsection{The set-multilinear component and rational constants}\label{sec:src:5.7}

The typed algorithms take syntactically set-multilinear integer circuits as input.
Two constructions bring other circuits into this form.
The first extracts the set-multilinear part of the polynomial of an arbitrary circuit, at a cost that is exponential in the number of groups.
The second removes rational constants.
Both keep track of the complete formal degree, so that \cref{src:5.1} still bounds the height of the result.
The first is used in \cref{sec:src:16}, and both are used in \cref{sec:src:19}.

Let the variables be divided into $d$ groups.
For a polynomial $P$ and a type $I\subseteq[d]$, let $\pi_I(P)$ be the sum of the terms of $P$ whose monomials have degree one in every group of $I$ and degree zero in all other groups.
The full set-multilinear component of $P$ is $\pi_{[d]}(P)$.
A circuit for $P$ need not be typed, and its gates may compute polynomials of high degree in a single group.
The component is nevertheless computed by a typed circuit.

\begin{proposition}\label{src:5.13}
For a division-free circuit of $s$ gates in $d$ designated variable groups, its full set-multilinear component is computed by a syntactically set-multilinear circuit of $O(3^ds)$ gates, with the corresponding polynomial overhead in the bit encoding, which includes the group types and is counted in the cost.
If the original circuit has complete formal degree at most $D$, the output has complete formal degree at most $D$.
\end{proposition}

\begin{proof}
At every gate retain one component for each type $I\subseteq[d]$, selecting the monomials of degree one in the groups in $I$ and of degree zero in all other groups.
So for each gate of the given circuit, with polynomial $P$, the new circuit has gates that compute $\pi_I(P)$ for all $I$.
At a variable of group $i$ the component of type $\{i\}$ is the variable, at a constant the component of empty type is the constant, and all other components of a leaf are zero.
At sums combine corresponding components, $\pi_I(P\pm Q)=\pi_I(P)\pm\pi_I(Q)$.
At a product use
\[
  \pi_I(PQ)=\sum_{J\subseteq I}\pi_J(P)\,\pi_{I\setminus J}(Q).
\]
This holds because the degree in each group is additive under multiplication.
A monomial of $PQ$ that has degree one in the groups of $I$ and degree zero elsewhere is a product of a monomial of $P$ and a monomial of $Q$ with the same property for complementary subsets $J$ and $I\setminus J$.
Higher multidegrees cannot contribute to the retained components.

Each group belongs to the left child, to the right child, or to neither, so the total number of product terms across all types is $3^d$.
This gives $O(3^d)$ new gates for each gate of the given circuit.
The children of the new products have disjoint types, and zero components may be given tagged zero leaves, so the new circuit is syntactically set-multilinear.
Degree bounds propagate, since a product adds its child bounds and a linear gate takes the maximum: by induction, every new gate derived from a gate $v$ has complete formal degree at most $D_v$.
The encoding includes the tags and the expanded adjacency lists.
\end{proof}

The extraction does not assume that the semantic degree at intermediate gates is bounded.
It is not polynomial in $d$ in general.

The second construction concerns circuits whose constant leaves are rational numbers $a/b$ written in binary.
Such a circuit is still free of division gates, and it computes a polynomial with rational coefficients.
The lemma writes this polynomial as an integer circuit divided by a single integer.
The integer is a power of the product of all denominators, and the power follows the complete formal degree gate by gate.

\begin{lemma}\label{src:5.14}
A division-free rational circuit of total binary encoding $S$ and complete formal degree $D$ has a representation $F/c$ with an integer numerator circuit $F$ and a nonzero integer scalar circuit $c$.
Their encoding length is polynomial in $S+\log(D+1)$, and their complete formal degrees are at most $2D$ and $D$, respectively.
The value of $c$ has $O(SD)$ bits and can be evaluated within time polynomial in the numerical $S,D$.
\end{lemma}

\begin{proof}
Take $\Delta$ to be the positive product of the denominators of the rational constant leaves, with $\Delta=1$ when none is needed.
Its bit length is $O(S)$, and it is computable in polynomial encoding time.
At a gate $v$ computing $f_v$ with degree tag $D_v$, the complete formal degree of $v$, construct the integer polynomial
\[
  F_v=\Delta^{D_v}f_v .
\]
This is done gate by gate.
At a rational leaf $a/b$ use the integer $a\Delta/b$, and at a variable $x$ use the product $\Delta x$.
At a product multiply the two integer children; their degree tags add.
At a linear gate rescale each child by $\Delta^{D_v-D_{\mathrm{child}}}$, omitting the factor if that exponent is zero, before addition or subtraction.
In each case the new gate computes $\Delta^{D_v}f_v$, and all constants of the new circuit are integers because every denominator divides $\Delta$.

For any positive integer $e$, a repeated squaring circuit for $\Delta^e$ has $O(\log(e+1))$ gates and complete formal degree $e$, since multiplication adds the exponent and the formal degree.
We claim that the circuit built for $F_v$ has complete formal degree at most $2D_v$.
The variable leaf, replaced by $\Delta x$, has degree two, and the integer that replaces a rational leaf has degree one.
Products preserve the bound by addition of tags.
Each rescaling preserves the bound $2D_v$, because the rescaled child is the product of a circuit of degree $D_v-D_{\mathrm{child}}$ with a circuit of degree at most $2D_{\mathrm{child}}$:
\[
  2D_{\mathrm{child}}+(D_v-D_{\mathrm{child}})\le 2D_v .
\]
Each exponent is supplied in binary with $O(\log(D+1))$ bits.
This yields the asserted polynomial encoding length without materializing every large scalar.

At the output let $c=\Delta^D$, or use the complete formal degree of the output if $D$ is only an upper bound and rescale accordingly.
Then the polynomial of the given circuit is $F/c$ with $F=F_{\mathrm{out}}$, and $c$ is given by a repeated squaring circuit of complete formal degree $D$.
The bit length of this scalar is $O(SD)$, and evaluating its integer value costs that length.
\end{proof}

This construction does not certify that $F/c$ is itself represented by an integer circuit.
Nor does it imply coefficientwise division modulo a prime that divides $c$.

\subsection{Exact coefficient moments of fixed order}\label{sec:src:5.8}

The preceding algorithms do more than test an identity.
Their reductions compute the norm $N_{\mathrm{sm}}(F)$ or $N_{\mathrm{pol}}(F)$ as an integer.
This numerical output changes which algebraic operations on coefficient arrays are available.
For example, a coefficientwise product of two polynomial arrays may be difficult to represent by a small ordinary arithmetic circuit, while the equality of that product to a supplied third array can be tested by a scalar moment.
We develop that distinction here, and apply it to the verification of Boolean gates in \cref{sec:src:5.11}.

Let $F_1,\dots,F_r$ be syntactically set-multilinear integer circuits on the same $d$ groups, with maximum alphabet size $m$.
Define
\begin{equation}\label{eq:src:5.8}
  H_r(F_1,\dots,F_r)=\sum_{u\in[m]^d}\ \prod_{j=1}^{r}F_j[u].
\end{equation}
We call $H_r$ the moment of order $r$ of the arrays $F_1,\dots,F_r$.
The norm $N_{\mathrm{sm}}(F)$ is the moment $H_2(F,F)$.
The internal factor partitions of the different circuits need not agree.
Let $S$ bound their total encoding and let $2^L$ bound the coefficient norm $\norm{F_j}_1$ of each output; the order $r$ is fixed.
Since
\[
  \abs{H_r}\le\prod_j\norm{F_j}_1\le 2^{rL},
\]
$rL+2$ bits of modulus suffice for signed recovery: the integer $H_r$ is determined by its residue modulo $2^{rL+2}$.
Here and below one may use different verified heights for different arguments.

The theorem extends \cref{src:5.9,src:5.11} from the pairing of two copies of one array to the product of $r$ arrays.
The arrays are arranged in a path, and each is joined to the next by $d$ index edges.

\begin{headline}
\begin{theorem}\label{src:5.15}
For each fixed $r\ge 1$, the exact signed integer in \eqref{eq:src:5.8} can be computed deterministically in time
\[
  (S+d+L+\log(2m))^{O_r(d^{1/4})}\,2^{O_r\left(d\log(2m)/\sqrt{\log(2d)}\right)} .
\]
For $S,L,m=\poly(d)$, the main exponential bound is attainable in polynomial space.
\end{theorem}
\end{headline}

\begin{proof}
For $r=1$ evaluate the polynomial at all ones modulo the safe precision $2^{L+2}$; the value $F_1(1,\dots,1)$ is $H_1(F_1)$.
Let $r\ge 2$.
Apply \cref{src:5.6} to every circuit with the same threshold $h$.
The moment is linear in each argument, so it is the sum, over the choices of one term from each of the $r$ expansions, of the moment of the chosen terms.
Fix one term from each expansion.
We call the $r$ chosen terms the copies $1,\dots,r$.

The network of the chosen terms has a vertex for every factor of every copy.
For each group $i$ and each successive pair of copies $j,j+1$, connect the factor containing $i$ in copy $j$ to the factor containing $i$ in copy $j+1$.
Each such edge carries an index of $q=\ceil{\log(2m)}$ bits.
A factor of the first or of the last copy is presented with one label for each group of its type, and a factor of an interior copy with two labels for each group, one from each neighbouring copy.
At an interior copy, the entry of a factor is set to zero if the two labels presented for any group disagree or are invalid.
Otherwise evaluate the indicated coefficient of the factor by the selector substitution, with invalid strings assigned zero as in the proof of \cref{src:5.9}.
Thus each $u\in[m]^d$ has exactly one consistent assignment of labels to all wires, in which every group $i$ carries the label $u_i$ on all its edges, and the weight of this assignment is the product in \eqref{eq:src:5.8} for the chosen terms.
Every other assignment has weight zero.
The contraction of the network is therefore the moment of the chosen terms.

The graph is bipartite, with the odd copies on one side and the even copies on the other.
It has $(r-1)dq$ Boolean wires and at most $3rd/h$ factor vertices.
Its maximum degree is at most $2hq$.

For the time bound we use \cref{src:5.2}.
Choose the same $K\le d^{1/32}$ as in the proof of \cref{src:5.9} and pad to $g=3K^8$ vertices, with $h=\ceil{3rd/g}$.
For sufficiently large $d$ this is below $d$.
The network is put in the form of \cref{src:5.2} as in that proof.
A setting of a vertex lists the labels on its index edges, of which there are at most $2h$, and the interaction of two vertices equates the labels on the edges between them.
The settings and equality factorizations satisfy
\[
  P=2hq,\qquad U=2(r-1)dq,\qquad gP=O_r(dq).
\]
Local entries are evaluated modulo the precision $2^{rL+2}$ needed for signed recovery, at polynomial cost in the factor description as encoded in bits, the degree and the precision.
There are $(S+d)^{O_r(d/h)}$ tuples of terms.
No contingency arrays of ordered slots are needed, because the group labels themselves organize the wires.
The estimates used for \eqref{eq:src:5.7} apply with constants that depend on $r$.
The contractions are accumulated modulo $2^{rL+2}$, and the signed integer is recovered only after the final sum.

For the version in polynomial space take $h=\ceil{d^{3/4}}$.
The graph has $O_r(d^{1/4})$ vertices and $M=(r-1)dq$ edges, and its maximum degree is $2hq=o(M^{9/10})$.
The conditions for the digit interpolation of \cref{src:5.10} hold, since the precision is polynomial and
\[
  v\log(B+1)=O_r\bigl(d^{1/4}\log d\bigr)=O(M).
\]
Stream the calls and the term choices, as before.
Exceptional cases of bounded degree use direct contraction.
All bit costs and the number of local calls are counted.
\end{proof}

The path of copies in this proof is a tensor network in the full sense, with the factors as its vertices.
It does not declare the whole coefficient tensor of a copy to be a single vertex whose description size goes uncounted.
In particular the argument survives internal partitions of the factor terms that are completely incompatible between the copies.

\subsection{An elementary saving}\label{sec:src:5.9}

There is a useful weaker statement that does not depend on either of the imported contraction algorithms.
It gives a fixed positive saving in the exponent of the number $m^d$ of coefficient indices, for every fixed order of the moment.
The contraction is carried out directly.
We find a constant fraction of the groups on which only one factor of each array depends, and sum over the labels of these groups before anything else.

\begin{proposition}\label{src:5.16}
For fixed $r\ge 1$ and $d\ge 8r$, the input of \cref{src:5.15} admits an exact deterministic computation in time
\[
  (S+d+L+\log(2m))^{O_r(1)}\,m^{(1-\eta_r)d},\qquad \eta_r=(24r)^{-r}.
\]
The proof uses none of the imported contraction theorems.
\end{proposition}

\begin{proof}
Set $h=\floor{d/(4r)}$, which is at least $d/(8r)$ because $d/(4r)\ge 2$.
Apply \cref{src:5.6} to each of the $r$ circuits with this $h$; we call the $r$ expansions the copies.
Each term of a copy of the streamed expansion has at most $3d/h\le 24r$ factors.
Fix a tuple of terms, one per copy.
Partition the $d$ groups by their incidence vector of factors across the $r$ copies: the vector of a group lists, for each copy, the factor of that copy whose type contains the group.
There are at most $(24r)^r$ classes.
Choose a largest class $I$, of size at least $\eta_rd$.
All groups of $I$ lie in the same factor of each copy, so exactly one factor from each copy touches $I$.
The union $U$ of the scopes of these $r$ incident factors, that is, of their types, has size at most $rh\le d/4$.
All other factors are independent of the labels on $I$.

Write $G_1,\dots,G_r$ for the incident factors and $T_1,\dots,T_r$ for their types.
First tabulate the product of those $r$ incident factors summed over the labels on $I$, as a function of the labels on $U\setminus I$:
\[
  \mathrm{Tab}(w)=\sum_{u_I\in[m]^{I}}\ \prod_{j=1}^{r}G_j\bigl[(w,u_I)|_{T_j}\bigr],\qquad w\in[m]^{U\setminus I}.
\]
This takes $m^{\abs{U}}$ local evaluations.
Then sum the collapsed table times the remaining factors over $[m]^{[d]\setminus I}$, with cost $m^{d-\abs{I}}$ local evaluations.
The result is the moment of the chosen tuple of terms.
Both costs are bounded by $m^{(1-\eta_r)d}$ up to fixed polynomial factors, since $\abs{U}\le d/4$, $\abs{I}\ge\eta_rd$ and $\eta_r\le 1/24$.

The streamed tuple count is $(S+d)^{O_r(1)}$ by \cref{src:5.6}, because $d/h\le 8r$.
Carry out all arithmetic modulo $2^{rL+2}$, evaluate each local factor on its supplied circuit, and recover the signed answer once all tuples have been added.
There is no assumption on intermediate coefficient heights.
The bounds hold uniformly for this fixed $r$, but the saving deteriorates with $r$.
\end{proof}

This weaker estimate has the advantage of a completely elementary contraction argument.

\subsection{A fixed exponent chosen in advance}\label{sec:src:5.10}

There is another quantitative use of the proof through \cref{src:5.2}.
In \cref{src:5.9} the parameter $K$ grows with $d$, and the exponent of the description length, which is of order $g=3K^8$, grows with it.
Instead of optimizing $K$ as a growing function of $d$, we may choose it once, depending on a desired constant saving.
The overhead exponent in the description length then becomes a constant.
The price is that the exponent $d\log(2a)$ of the dense count is reduced only to an arbitrarily small constant fraction $\varepsilon$ of itself.

\begin{theorem}\label{src:5.17}
For every fixed $\varepsilon>0$, the set-multilinear positive norm, the general polarized norm with the promises of \cref{src:5.9}, and any typed moment of fixed order can be computed exactly in time
\[
  2^{\varepsilon d\log(2a)}\,(S+d+L+a)^{C_{\varepsilon,r}},
\]
where $a=m$ for the typed problems and $a=t+1$ for the general problem.
The exponent $C_{\varepsilon,r}$ is independent of $S,d,L,a$; here $r$ denotes the fixed moment order when relevant.
\end{theorem}

\begin{proof}
In the proof of \cref{src:5.9} or \cref{src:5.15}, choose one sufficiently large attainable $K$, so that $g=3K^8$ is now a constant.
Choose $h=\ceil{C_rd/g}$ with $C_r=6$ in the case of two copies and $C_r=3r$ in the case of $r$ copies.
As before $gP=O_r(dq)$ and $U=O_r(dq)$, and $K^2\ell\le U+gP/K+K^2$.
The leading exponent in the contraction bound \eqref{eq:src:5.1} is therefore
\[
  e_jK^2\ell+2gP/K=O_r\bigl((e_j+1/K)\,dq\bigr)+O_r(K^2),
\]
with the constants of the imported bit model included.
For the general polarized case the entry evaluations contribute $O(h)$ to the logarithm, and $h\le C_rd/g+1$.
The number $q$ of bits of an index is at most $2\log(2a)$.
By taking $K$ large, $e_j+1/K$ and $1/g$ can simultaneously be made so small that these terms together are at most $\varepsilon d\log(2a)$, with some slack reserved for rounding.

All remaining factors in \eqref{eq:src:5.1}, the count of term tuples, and the contingency count $(d+1)^{O(g^2)}$ are polynomials in the numerical parameters for this fixed $K$, with exponents that depend only on $K$ and $r$.
The fixed finite range of degrees in which $h<d$ fails is handled by dense computation and absorbed into $C_{\varepsilon,r}$.
The same exact residue recovery returns the numerical norms or moments.
\end{proof}

This argument uses the full contraction algorithm and the representation of the input.
It does not go through with black-box access to a procedure that only answers yes or no to an identity test.

\subsection{Verification of nonlinear gate identities}\label{sec:src:5.11}

We return to the coefficientwise product of two arrays, which is also called their Hadamard product.
An ordinary circuit for a Hadamard product is not required for a verifier.
Given arrays $A,B,C$, the residual
\begin{equation}\label{eq:src:5.9}
  E=H_2(C,C)-2H_3(C,A,B)+H_4(A,A,B,B)=\sum_u\bigl(C[u]-A[u]B[u]\bigr)^2
\end{equation}
detects all errors, including cancellations in the descriptions of the arrays.
It is an integer computed without error, and it is zero only if $C[u]=A[u]B[u]$ at every position $u$.
This observation gives a concrete verification interface for Boolean truth tables.

Consider a Boolean circuit over the basis of AND and NOT gates.
For a gate $v$ and an assignment $u$ of the inputs, let $R_v(u)\in\{0,1\}$ be the value of $v$ on $u$; we call $R_v$ the truth array of $v$.
Divide the inputs into $d$ groups.
An assignment of the inputs of one group is a label of that group, an assignment $u$ of all inputs is a tuple of $d$ labels, and $R_v$ becomes an array of the kind studied above, with one index for each group.
The truth arrays satisfy $R_v=1-R_a$ at a NOT gate $v=\neg a$ and $R_v=R_aR_b$ at an AND gate $v=a\wedge b$, entry by entry, and the circuit is unsatisfiable when the array of its output gate is zero.
Suppose that for every gate we are handed a typed integer circuit $F_v$ which is claimed to compute the truth array $R_v$ multiplied by a fixed nonzero integer $\Lambda$.
With $\Lambda=1$ these are the truth arrays themselves, and a general $\Lambda$ leaves room for a common denominator that has been cleared.
The claim is not trusted.
The verifier checks the relations between the supplied arrays that the gates impose, and the relation at an AND gate is a coefficientwise product of the kind that \eqref{eq:src:5.9} tests.

\begin{theorem}\label{src:5.18}
Partition the original inputs of a Boolean circuit over the AND/NOT basis into $d$ groups.
Suppose we are given integer syntactically set-multilinear circuits for arrays $F_v$, one for each gate $v$, and a single nonzero integer scale $\Lambda$.
The cost counts the full encoding length, the certified complete formal degrees and the numerical height bounds, including the bit length of $\Lambda$.
Let the domain of input assignments contain exactly the possible assignments of the original inputs.

The identities
\begin{equation}\label{eq:src:5.10}
\begin{aligned}
  F_v[u]&=\Lambda\,R_v(u) &&\text{at a known input or constant leaf,}\\
  F_v[u]&=\Lambda-F_a[u] &&\text{at a NOT gate } v=\neg a,\\
  \Lambda F_v[u]&=F_a[u]\,F_b[u] &&\text{at an AND gate } v=a\wedge b,\\
  F_{\mathrm{out}}[u]&=0 &&\text{at the output}
\end{aligned}
\end{equation}
can be verified exactly by a constant number of moments of orders at most four per gate, with the resource bounds of \cref{src:5.15,src:5.17}, or the elementary bound of \cref{src:5.16} where applicable.
Acceptance proves that the Boolean circuit is unsatisfiable.
Conversely, for an unsatisfiable circuit, the true scaled truth arrays pass every check, if those arrays are supplied in representations of the kind whose cost is counted here.
\end{theorem}

\begin{proof}
Each identity in \eqref{eq:src:5.10} is tested through the sum of the squares of its residuals over all assignments $u$.
The sum is expanded into moments, the moments are computed as integers, and positivity over the integers shows that the sum vanishes only when every residual does.

Step 1: the checks.
For each AND gate compute
\[
  \Lambda^2H_2(F_v,F_v)-2\Lambda H_3(F_v,F_a,F_b)+H_4(F_a,F_a,F_b,F_b).
\]
It is the sum of the squared integer residuals $\Lambda F_v[u]-F_a[u]F_b[u]$ in that identity.
It vanishes if and only if the identity holds at every assignment.
For a leaf or a NOT gate, the residual is linear in the given arrays and in the known leaf array or the array of all ones, which we denote by $J$.
Its squared norm is a sum of moments of order at most two.
At a leaf the sum is
\[
  \sum_u\bigl(F_v[u]-\Lambda R_v(u)\bigr)^2=H_2(F_v,F_v)-2\Lambda H_2(F_v,R_v)+\Lambda^2H_2(R_v,R_v),
\]
and at a NOT gate the sum $\sum_u\bigl(F_v[u]+F_a[u]-\Lambda J[u]\bigr)^2$ expands in the same way into six moments of order two.
At the output the sum is $H_2(F_{\mathrm{out}},F_{\mathrm{out}})$.
The known input arrays are products of group sums, with the allowed labels of the distinguished group selected for the input bit.
For an input bit that belongs to group $c$, the array is one at $u$ when the label $u_c$ gives this bit the value one.
Its polynomial is the sum of the variables of group $c$ with such labels, multiplied, for each other group, by the sum of all variables of that group.
The polynomial of $J$ is the product over all groups of the sum of the variables of the group, and a constant leaf has the array $J$ or the zero array.
These arrays have directly constructible typed circuits.
If alphabets are padded, use the indicator of the valid assignments in place of $J$, and put zero on invalid labels in the known arrays.
The checks on valid assignments are never weakened by such padding.

Step 2: certified precision.
To guarantee soundness for arbitrary supplied encodings, validate the syntax of the circuits, their types, their complete formal degrees and the encoded scale, which must be nonzero.
\Cref{src:5.1} gives a numerical height bound for every checked integer output.
One may not accept an unsupported promise of small height from the witness.
The precisions of the moments and the scalar arithmetic in the final residuals are chosen from these certified heights and the bit length of the scale.
Thus all residuals are obtained as integers, not just as residues that happen to be zero.
The one available sign inference uses integer positivity.

Step 3: soundness.
If the checks pass, topological induction on the Boolean circuit gives $F_v[u]=\Lambda R_v(u)$ for every assignment $u$ and every gate $v$.
At a leaf this is the first identity.
The NOT equation preserves this property, since $\Lambda-\Lambda R_a(u)=\Lambda R_v(u)$.
At an AND gate the two preceding equalities give
\[
  \Lambda F_v[u]=\Lambda^2R_a(u)R_b(u),
\]
and since $\Lambda\ne 0$ in the integers, cancellation gives the desired identity $F_v[u]=\Lambda R_a(u)R_b(u)=\Lambda R_v(u)$.
The check that the output array is zero then implies that $R_{\mathrm{out}}(u)=0$ for every $u$, so there is no satisfying assignment.

Step 4: the converse.
The true scaled tables $F_v=\Lambda R_v$ of an unsatisfiable circuit satisfy \eqref{eq:src:5.10} identically.
This proves the converse, conditional on their supplied representations.
\end{proof}

\Cref{src:5.18} is a verifier of supplied representations.
It does not show that the truth arrays of arbitrary Boolean circuits always have small representations in the required syntax.
The moments used in this section have fixed order.
\Cref{sec:src:13} needs moments whose order grows with the input, and it begins with an algorithm whose dependence on the order is explicit.
\Cref{sec:src:6} turns to a class of counting algorithms that does not introduce auxiliary gate variables into the assignment domain.

\section{Counting the nonzero entries of a table with few values}\label{sec:src:13}

In \cref{sec:src:5} we computed the mixed moment \eqref{eq:src:5.8} of a fixed number $r$ of implicit coefficient arrays.
The constants in \cref{src:5.15,src:5.16} depend on $r$ in a way that is not made explicit.
Those results do not alone justify letting the order of the moment grow with the length of the input.
In this section the order grows, and we use moments of growing order to count.

The counting problem is the following.
A small circuit describes an integer table with one entry $f(x)$ for each assignment $x\in\{0,1\}^n$, and we want the number of assignments with $f(x)\neq 0$.
As in \cref{sec:src:5}, the table has exponentially many entries and is never written out.
A nondeterministic read-once program is an example.
It assigns to each input the number of its accepting paths, and the task is to count the inputs on which that number is positive.
Summing the path counts is easy, because their sum is the moment of order one.
It is the wrong answer when two paths accept the same input.

If the possible path counts are few, we can recover the number of distinct accepting inputs from a few moments.
For instance, if every entry of a table is $0$ or $2$, then the number of nonzero entries is half the sum of the entries.
We need not know the possible values in advance.
We can learn them from the succinct description of the table by a circuit, and we can detect the exceptional parts of the input cube on which this learning fails.
The algorithm splits such a part into two halves and continues on each half.
Exceptional assignments therefore increase the running time, and the count stays exact.

The moment algorithm is \cref{src:13.1}.
For $j$ tables on $m$ binary variables it saves the fraction $2^{-j-1}$ of the exponent $m$, and its overhead is explicit in $j$.
\Cref{src:13.2} recovers the set of values and the number of zero entries from moments, and \cref{src:13.3} is the counting theorem with exceptional assignments.
\Cref{src:13.4} applies it to programs in which all but a few inputs have a small number of accepting paths.
When the table is a short sum of products across a split of the input, many more values can be allowed; this is \cref{src:13.5}.
\Cref{src:13.6} shows that fewer consecutive moments than \cref{src:13.2} uses do not suffice.

\subsection{Mixed moments of growing order}\label{sec:src:13.1}

The elementary algorithm of \cref{src:5.16} already saves the fixed fraction $\eta_r=(24r)^{-r}$ of the exponent for each fixed order $r$.
Its overhead is a power of the input size whose exponent $O_r(1)$ is not specified.
To let the order grow with the number of variables we need a bound in which the order appears explicitly, both in the saving and in the overhead.
This subsection gives such a bound.
The proof is elementary.
It uses the two decomposition lemmas of \cref{sec:src:5.3} and none of the imported contraction theorems.

We fix the notation.
In this section every group is binary.
A typed coefficient DAG on $m$ binary groups is a syntactically set-multilinear integer circuit in the sense of \cref{sec:src:5.1} whose $i$th group consists of two variables $X_{i,0}$ and $X_{i,1}$, for $1\le i\le m$, and whose output has full type.
Every monomial of the output polynomial $F$ then has the form $X_{1,x_1}\cdots X_{m,x_m}$ for a string $x\in\{0,1\}^m$.
We call $x$ an assignment, we write $F[x]$ for the coefficient of this monomial, and we call the function $x\mapsto F[x]$ the coefficient table of the DAG.
The table has $2^m$ entries, and the DAG can be much smaller.
The letter $m$ now counts the groups.
In \cref{sec:src:5} the groups were counted by $d$ and $m$ was the size of a group, so the results of that section are applied here to $m$ groups of size two.

Given $j$ such DAGs $F_1,\dots,F_j$ on the same $m$ groups, their mixed coefficient moment is the integer
\[
  \sum_{x\in\{0,1\}^m}\ \prod_{k=1}^{j} F_k[x]
\]
of \eqref{eq:src:5.8}.
If all $F_k$ are the same DAG with table $f$, this is the moment $\sum_x f(x)^j$ of order $j$.
The $j$ DAGs need not be related to each other in any way.

The algorithm computes with residues.
The residue precision is a number $B$ of bits, and all arithmetic is carried out modulo $2^B$.
If the moment is known to have absolute value less than $2^{B-1}$, then it is the only integer in the interval $[-2^{B-1},2^{B-1})$ with the computed residue.
We call the passage from the residue to this integer centered residue decoding.

The next theorem computes a mixed moment of $j$ tables in time about $2^{m-m/2^{j+1}}$.
The overhead is a power of the input size with exponent $O(j^22^j)$, so the bound is of use as long as $2^j$ stays well below $\sqrt m$.

\begin{theorem}\label{src:13.1}
Let $j\ge 1$, and let $j$ typed coefficient DAGs on $m$ binary groups be given, of total encoding length $S$, together with a residue precision of $B$ bits.
Their mixed coefficient moment modulo $2^B$ can be computed deterministically, in polynomial space, in time $T$ satisfying
\[
  \log_2 T\le m-m2^{-j-1}+O\bigl(j^2 2^j\log(S+m+B+j+2)\bigr).
\]
The implied constant is absolute.
If the exact signed answer is known to have magnitude less than $2^{B-1}$, it is recovered by centered residue decoding.
\end{theorem}

The proof splits every DAG into a sum of products of small factors and treats one product from each DAG at a time.
In such a tuple of products every group lies in $j$ factors, one for each DAG.
Suppose the factors can be divided into two classes so that many groups meet only factors of the first class and many other groups meet only factors of the second class.
Then the sum over all assignments breaks into two inner sums that do not interact, and neither inner sum ranges over all $m$ groups.
A random division makes a given group meet only factors of one prescribed class with probability $2^{-j}$.
Because the factors are small, the number of such groups stays close to its mean, and the method of conditional expectations finds a good division deterministically.

\begin{proof}[Proof of \cref{src:13.1}]
Let $h=\lfloor m/(16j2^j)\rfloor$.

Step 1 (small $m$).
If $h<1$, we enumerate the $2^m$ assignments directly and evaluate the $j$ coefficients at each of them.
In this case $m<16j2^j$, so the lost saving $m2^{-j-1}$ is less than $8j$, and the additive term in the bound absorbs it.
From now on $h\ge 1$.
Then $m\ge 32$ and $h<m$.

Step 2 (decomposition).
We use the balanced decomposition of \cref{src:5.5} and its streamed iteration, \cref{src:5.6}, with the threshold $h$, to express each DAG as a sum of products of factors on at most $h$ groups.
Each factor is a typed circuit, and in every product the types of the factors partition the $m$ groups.
A product has at most $3m/h$ factors.
We call a choice of one product from each of the $j$ DAGs a tuple of terms.
The number of choices of product terms across all $j$ copies is $(S+m)^{O(jm/h)}$, and the tuples can be generated one at a time in polynomial space.
The coefficient table of a sum is the sum of the tables, so the mixed moment is the sum, over all tuples of terms, of the mixed moment of the $j$ chosen products.
At each chosen tuple its factors form $j$ partitions of the groups, with every group in exactly one factor in each copy.

Step 3 (a random coloring).
Fix a tuple of terms and color each of its factors red or blue.
A group is private to the red factors if all its $j$ factors are red, and analogously private to blue.
Let $N_{\mathrm{red}}$ and $N_{\mathrm{blue}}$ be the numbers of groups that are private to red and to blue.
Suppose first that the colors are independent and fair.
A given group is private to red with probability $2^{-j}$, so each of the two counts has mean
\[
  \mu=m2^{-j}.
\]
The indicators of two groups are independent when the groups share no factor.
Each group shares a factor with at most $j(h-1)$ others, since each of its $j$ factors contains at most $h$ groups.
Every covariance of two indicators is at most $2^{-j}$, because it is at most the probability that the first of the two groups is private.
The variance of $N_{\mathrm{red}}$ is the sum of the covariances over all ordered pairs of groups, and a group forms a pair with nonzero covariance with at most $1+j(h-1)\le jh$ groups, itself included.
The same holds for $N_{\mathrm{blue}}$.
Thus the sum of the variances of the two counts is at most
\[
  2mjh2^{-j}\le \mu^2/8 ,
\]
where the inequality uses $h\le m/(16j2^j)$.

Step 4 (fixing the colors).
We fix the colors of the factors one at a time.
At each step we choose the color that minimizes the conditional expectation of the sum of the squared deviations
\[
  (N_{\mathrm{red}}-\mu)^2+(N_{\mathrm{blue}}-\mu)^2 ,
\]
given the colors fixed so far and with the remaining colors independent and fair.
The smaller of the two conditional expectations is at most their average, so the conditional expectation does not increase from one step to the next.
Each expectation is computable exactly from probabilities that involve one or two groups, and therefore at most $2j$ factor colors.
Indeed, after the squares are expanded, the expectation is a combination of the probabilities that one group is private to a color and that two groups are both private to it.
Such a probability is zero if one of the factors involved already has the other color, and it is $2^{-t}$ otherwise, where $t$ is the number of factors involved that are not yet colored.
At the start the conditional expectation is the sum of the two variances.
Its final value, which is the value of the squared deviations for the coloring that has been found, is therefore at most $\mu^2/8$.
In particular each count differs from $\mu$ by less than $\mu/2$, and each color has at least $m2^{-j-1}$ private groups.

Step 5 (the sum for a colored tuple).
Write $I$ and $J$ for the sets of groups private to red and to blue, and $K$ for the remaining groups.
A red factor contains no group of $J$, and a blue factor contains no group of $I$.
Each factor is a function of the labels of the groups in its own type.
For the selected tuple of terms the required sum is therefore
\begin{equation}\label{eq:S10:colored-sum}
  \sum_{x_K}\Biggl(\sum_{x_I}\prod_{f\ \mathrm{red}} f(x_I,x_K)\Biggr)
  \Biggl(\sum_{x_J}\prod_{g\ \mathrm{blue}} g(x_J,x_K)\Biggr),
\end{equation}
where $x_I$, $x_J$ and $x_K$ run over the labels of the groups in $I$, $J$ and $K$, and each factor is evaluated at the labels of its own groups.

Step 6 (cost).
For each $x_K$ the two inner sums in \eqref{eq:S10:colored-sum} are computed one after the other.
The cost is polynomially many local operations per assignment, in at most
\[
  2^{m-\abs{I}}+2^{m-\abs{J}}\le 2^{\,m-m2^{-j-1}+1}
\]
assignments.
Individual factors are evaluated by selector substitution, as in \cref{sec:src:5.4}: the variable of each group that the label selects is set to one, and the other variable of the group is set to zero.
This evaluates the circuit of the factor and does not store its full table.
Summing over the streamed tuples of terms multiplies the cost by $(S+m)^{O(jm/h)}$.
Since $h\ge 1$, we have $h\ge m/(32j2^j)$ and therefore $jm/h=O(j^22^j)$, which gives the stated additive logarithmic overhead.
All arithmetic can be modular, and the colored tuple and the subsequent sums occupy polynomial space.
The argument does not require the signs of the coefficients to agree or the partitions of the $j$ copies to be identical.
\end{proof}

\begin{remark}\label{src:13.1:rem1}
The idea of private groups has antecedents in the decomposition of read-$k$ branching programs \cite{NST17}.
What matters for the present application is the deterministic variance calculation and the explicit dependence on $j$.
For polynomial numerical parameters and each fixed $\eta>0$, every order $j\le(1/2-\eta)\log_2 m$ yields a saving of order $m2^{-j}$.
\end{remark}

\subsection{The set of values and the number of zeros}\label{sec:src:13.2}

The moments of a table carry information about the values that the table takes.
This subsection makes the information exact.
The moments through order $2r$ decide whether the table has at most $r$ distinct values, and if it has, they give a polynomial that vanishes on the observed values and, from it, the number of zero entries.
No list of candidate values is needed.

Let an integer coefficient table $f(x)$ be specified on a subcube, that is, on the set of assignments that extend a fixed partial assignment.
Write
\[
  \mu_i=\sum_x f(x)^i ,
\]
with $\mu_0$ the number of its entries.
We call the set of distinct values of the table its alphabet.
This use of the word is unrelated to the alphabet size of a group in \cref{sec:src:5}.
The zero mass of the table is the number of entries equal to zero.
For integer weights $w(x)$, the weighted moments are $\mu^w_i=\sum_x w(x)f(x)^i$, and the weighted zero mass is the sum of $w(x)$ over the assignments $x$ with $f(x)=0$.
We call the weights separable when they are a product $w(x)=\prod_i w_i(x_i)$ of one integer weight for each group and each of its two labels.
Separable weights are the coefficient table of a typed circuit, namely the product of the linear forms $w_i(0)X_{i,0}+w_i(1)X_{i,1}$.
A weighted moment of order $i$ is then the mixed moment of $i$ copies of the DAG of $f$ and of this one circuit.

The link between moments and values is the Hankel matrix $(\mu_{i+j})_{0\le i,j\le r}$.
It is a Gram matrix over the rationals: for each $x$ its contribution is the outer product of the vector $(1,f(x),\dots,f(x)^r)$ with itself.
For a rational vector $c=(c_0,\dots,c_r)$ and the polynomial $p_c(Z)=\sum_i c_iZ^i$ this gives
\begin{equation}\label{eq:S10:gram}
  \sum_{i,j=0}^{r} c_ic_j\,\mu_{i+j}=\sum_x p_c\bigl(f(x)\bigr)^2 .
\end{equation}
The right side is a sum of squares of rational numbers, and it vanishes only if $p_c$ vanishes at every value of $f$.
A positive semidefinite matrix sends $c$ to zero as soon as its quadratic form vanishes at $c$.
The kernel of the Hankel matrix therefore consists of the coefficient vectors of the polynomials of degree at most $r$ that vanish on the alphabet.
If $f$ has $l$ distinct values, the rank of the Hankel matrix is the rank of the Vandermonde matrix of these values, which is $\min(l,r+1)$.
This is where integer positivity certifies the size of the alphabet.
A rank computation over a finite field would not certify it, because there a sum of squares can vanish while its terms do not.

The lemma below turns this observation into a procedure.
It is the place where the values of the table are learned, and \cref{src:13.3,src:13.5} call it.

\begin{lemma}\label{src:13.2}
Unweighted moments through order $2r$ determine whether a nonempty integer table has at most $r$ distinct values.
In the affirmative case they yield a polynomial $p_0$ of degree at most $r-1$ whose value at every entry of the table is the indicator of zero.
The weighted zero mass for any separable signed weights is then a linear combination of weighted moments of orders at most $r-1$.
The reconstruction has polynomial bit cost in the moment lengths and $r$.
\end{lemma}

\begin{proof}
For $s\ge 1$ let $M_s=(\mu_{i+j})_{0\le i,j\le s-1}$ be the leading Hankel block of size $s$.
It involves the moments through order $2s-2$.
Let $l$ be the number of distinct values of the table.
By \eqref{eq:S10:gram}, applied with $s-1$ in place of $r$, the block $M_s$ is singular if and only if some nonzero polynomial of degree at most $s-1$ vanishes at all $l$ values.
This happens if and only if $s\ge l+1$.
So the first singular leading Hankel block occurs at size $l+1$.

Step 1 (the test).
The blocks $M_1,\dots,M_{r+1}$ involve the moments through order $2r$.
If no singular block of size at most $r+1$ exists, then $l\ge r+1$ and the cap fails.
Otherwise the size of the first singular block is $l+1$, and $l\le r$.

Step 2 (the kernel polynomial).
Assume $l\le r$.
The block $M_{l+1}$ has rank $l$, and by \eqref{eq:S10:gram} its kernel is spanned by the coefficient vector of the monic polynomial of degree $l$ that vanishes on the alphabet.
We solve for this monic kernel polynomial $q(Z)=Z^l+\sum_{i<l}c_iZ^i$ of degree $l$ from the preceding invertible block.
The first $l$ rows of the kernel equation for $M_{l+1}$ read
\[
  M_l\,(c_0,\dots,c_{l-1})^{T}=-(\mu_l,\dots,\mu_{2l-1})^{T}.
\]
The coefficients of the kernel polynomial satisfy this system, and the system has only one solution because $M_l$ is invertible.
The squared norm of the solution $q$ is therefore $\sum_x q(f(x))^2=0$, so $q$ is the product of $Z-a$ over the observed alphabet.
There is no need to factor it.

Step 3 (the indicator of zero).
If $q(0)\ne 0$, then zero is not a value of the table, and we take $p_0=0$.
Otherwise put $Q(Z)=q(Z)/Z$.
The values of the table are distinct roots of $q$, so $Q(0)\neq 0$, and $Q$ vanishes at every nonzero value.
Hence $p_0(Z)=Q(Z)/Q(0)$ is the desired indicator on the alphabet.
Its degree is $l-1\le r-1$.

Step 4 (the zero mass).
Write $[Z^i]Q$ for the coefficient of $Z^i$ in $Q$.
Since $p_0(f(x))$ is one when $f(x)=0$ and zero otherwise, the zero mass with weights $w(x)$ is
\[
  \sum_x w(x)\,p_0\bigl(f(x)\bigr)=\sum_i [Z^i]Q\;\mu^w_i\,/\,Q(0) ,
\]
and it is zero in the case $p_0=0$.
Only weighted moments of orders at most $l-1\le r-1$ occur.

Step 5 (cost).
Fraction-free elimination, or elimination with exact rational numbers, is charged for the minors of the moment matrix, which have polynomial size in the lengths of the moments and in $r$.
The final division is an exact computation over the rationals.
When the weights are integers the answer is an integer.
\end{proof}

\begin{example}\label{src:13.2:ex1}
Suppose that every entry of the table is $0$ or $2$ and that both values occur.
Then $l=2$ and $q(Z)=Z(Z-2)$, so that $Q(Z)=Z-2$ and $p_0(Z)=1-Z/2$.
The zero mass is $\mu_0-\mu_1/2$.
This is the computation from the beginning of the section: the number of nonzero entries is half the sum of the entries.
\end{example}

\subsection{Counting with exceptional assignments}

\Cref{src:13.2} applies to a table that has few values on a whole subcube.
A table given by a circuit will often satisfy this only in part: most entries lie in a small set of values, and some do not.
We now allow such exceptions, and we do not ask where they are.
The algorithm runs the test of \cref{src:13.2} on a subcube.
If the test fails, it fixes one more input bit and tries the two halves.
A subcube can fail only if it contains an exceptional assignment, so the number of subcubes that are visited is bounded in terms of the number of exceptions.

The table $f$ is the coefficient table of an integer typed coefficient DAG on $n$ binary groups, and $S$ denotes the encoding length of the DAG.
The coefficient bit height is at most $L$ when $\abs{f(x)}\le 2^L$ for every assignment $x$.
The weights are separable in the sense of \cref{sec:src:13.2}, and their total product bit height is at most $H$ when $\abs{w(x)}\le 2^H$ for every $x$.
The weighted nonzero count is the sum of $w(x)$ over the assignments $x$ with $f(x)\neq 0$.
When all weights are one it is the number of nonzero entries.
A prefix subcube of depth $i$ is the set of assignments whose first $i$ bits are a given string.

The theorem counts the nonzero entries in time about $2^{n-\delta(n-\log_2 Q_*)}$, where $\delta=2^{-2r-1}$ is the saving of \cref{src:13.1} at order $2r$ and $Q_*$ is about twice the number of exceptions.
Without exceptions the whole saving $\delta n$ is kept.
With at most $2^{(1-\epsilon)n}$ exceptions about the fraction $\epsilon$ of it is kept.

\begin{theorem}\label{src:13.3}
Suppose an integer typed coefficient DAG on $n$ binary groups, of encoding length $S$, has coefficient bit height at most $L$, and separable signed weights have total product bit height at most $H$.
Assume that some set of at most $r$ integer values contains its coefficients outside at most $q$ assignments.
Neither this alphabet nor the exceptional assignments need be supplied.
There is an exact algorithm for its weighted nonzero count, with polynomial space and time $T$ satisfying
\begin{align*}
  \log_2 T&\le n-\delta(n-\log_2 Q_*)\\
  &\qquad{}+O\bigl(r^2 2^{2r}\log(S+n+L+H+r+2)+\log(n+2)\bigr),\\
  \delta&=2^{-2r-1},\qquad Q_*=\max(1,\min(2^n,2q)).
\end{align*}
The algorithm is exact independently of the promise on the exceptional assignments, which controls only time.
\end{theorem}

\begin{proof}
The algorithm is a recursion over prefix subcubes that starts from the whole cube.

Step 1 (one node).
Consider the current prefix subcube, of depth $i$.
Substituting the selector values of the prefix for the variables of the first $i$ groups turns the DAG into a typed coefficient DAG on the remaining $n-i$ groups, and its table is the restriction of $f$ to the subcube.
On the current prefix subcube compute its unweighted moments through order $2r$ using \cref{src:13.1}; the moment of order $k$ is the mixed moment of $k$ copies of the restricted DAG.
Their heights are bounded by the number of remaining bits plus $2rL$ and the charged sign margin, since $\abs{\mu_k}\le 2^{n-i}2^{kL}$.
A residue precision of this many bits is used, and the moments are recovered by centered residue decoding.
Test the alphabet by \cref{src:13.2}.
On success use its weighted formula for the zero mass and subtract the result from the total weight of the subcube.
Weighted moments are contractions of the required copies with one additional typed circuit for the product weight.
They have orders at most $r-1$, so \cref{src:13.1} computes them with at most $r$ DAGs, and their heights grow by at most $H$.
If the test fails, split the subcube on the next bit and recurse on the two halves.

Step 2 (exactness).
The process terminates at singleton subcubes at the latest, because a table with one entry has one value.
Here we use $r\ge 1$; for $r=0$ every assignment is exceptional, and direct enumeration meets the bound.
Each terminal count is exact and the terminal regions partition the input cube.
The sum of the terminal counts is therefore the weighted nonzero count.
This step uses no assumption on the table.

Step 3 (the number of nodes).
A subcube without exceptional assignments takes at most $r$ values and passes the test.
A failed node therefore contains at least one exceptional assignment.
The failed nodes of one depth are disjoint subcubes, so at depth $i-1$ there are at most $\min(2^{i-1},q)$ of them.
Hence at depth $i\ge 1$ at most $\min(2^i,2q)$ nodes are visited, whether successful or not.
Together with the root, at most $\min(2^i,Q_*)$ nodes are visited at every depth $i\ge 0$.

Step 4 (time).
The local time on $n-i$ groups is bounded by $2^{(1-\delta)(n-i)+A}$, where the common overhead $A$ is the displayed big-$O$ term without $\log(n+2)$.
Indeed \cref{src:13.1} is called with at most $2r$ DAGs, and for $j\le 2r$ its exponent $m-m2^{-j-1}$ on $m=n-i$ groups is at most $(1-\delta)(n-i)$ and its overhead is $O(r^22^{2r}\log(S+n+L+H+r+2))$.
The number of calls at a node is $O(r)$, and the elimination of \cref{src:13.2} is polynomial in $r$ and in the moment lengths.
Then
\begin{equation}\label{eq:S10:tail-sum}
  \sum_{i=0}^{n}\min(2^i,Q_*)\,2^{(1-\delta)(n-i)+A}\le (n+1)\,2^{\,n-\delta(n-\log_2 Q_*)+A}.
\end{equation}
To see this, put $i_*=\log_2 Q_*$.
For $i\le i_*$ the term with index $i$ equals $2^{(1-\delta)n+\delta i+A}$, which is at most $2^{(1-\delta)n+\delta i_*+A}$.
For $i>i_*$ it is at most $Q_*2^{(1-\delta)(n-i_*)+A}$.
Both bounds are equal to $2^{n-\delta(n-i_*)+A}$.
The sum \eqref{eq:S10:tail-sum} counts every failed alphabet test, and not just the eventual leaves.
Depth-first recursion retains only polynomial workspace and the numerically charged coefficients.
\end{proof}

\begin{remark}\label{src:13.2:rem1}
In particular, for polynomial parameters and $q\le 2^{(1-\epsilon)n}$, every $r\le(1/4-\eta)\log_2 n$ gives time $2^{n-\Omega_\epsilon(n2^{-2r})}$ for fixed positive $\epsilon,\eta$.
Here $n-\log_2 Q_*\ge\epsilon n-1$, and the overhead $O(r^22^{2r}\log n)$ is of smaller order than $\delta\epsilon n$ because $2^{2r}\le n^{1/2-2\eta}$.

With the contraction theorem for a fixed number of copies, \cref{src:5.15}, in place of \cref{src:13.1}, a fixed $r$ instead gives time
\[
  (q+1)\,2^{O_r(n/\sqrt{\log n})}
\]
under the numerical hypotheses of that theorem.
This second deduction depends on the imported contraction results behind \cref{src:5.15}.
The elementary algorithm of \cref{src:13.3} does not depend on them.
\end{remark}

\subsection{Programs of bounded ambiguity}

We return to the example from the beginning of the section.
A nondeterministic program can accept an input in several ways.
The number of ways is the coefficient table of a typed circuit that is read off from the program, and we call this number the ambiguity of the input.
If the ambiguity is at most $R_a$ on all but a few inputs, the recursion of \cref{src:13.3} counts the inputs that the program accepts.
In this application the possible values $0,1,\dots,R_a$ are known beforehand and are nonnegative.
This allows a cheaper test than \cref{src:13.2}.
Moments of order $R_a+1$ are enough, while the general test for $R_a+1$ unknown values uses order $2R_a+2$.

We consider two models.
A negation normal form on the variables $x_1,\dots,x_n$ is a Boolean circuit of AND and OR gates whose leaves are constants and literals; a literal is a variable or its negation.
Gates may be shared.
The form is decomposable if, at every AND gate, the subcircuits below the arguments contain pairwise disjoint sets of variables.
We define the number of accepting parses of an assignment at each gate by induction.
At a literal it is one if the assignment satisfies the literal and zero otherwise.
At an OR gate it is the sum of the numbers at the arguments, and at an AND gate it is their product.
The number at the output gate is positive if and only if the form accepts the assignment.
We call the form normalized when every subcircuit without variables has been replaced by the constant that it computes.
The true constant then has one accepting parse and the false constant has none.

A nondeterministic branching program is a directed acyclic graph with a source, an accepting sink and a rejecting sink.
Each inner node is either a decision node, which is labeled by a variable and has one outgoing edge for each of the two values of the variable, or a choice node, which has no label and any number of outgoing edges.
The program is syntactically read-once if no path contains two decision nodes with the same variable.
An accepting parse of an assignment is a path from the source to the accepting sink that leaves every decision node through the edge given by the assignment.

\begin{corollary}\label{src:13.4}
A normalized decomposable negation normal form or syntactically read-once nondeterministic branching program whose number of accepting parses is at most $R_a$ outside $q$ assignments admits the adaptive count of \cref{src:13.3} with moment order $R_a+1$ and saving parameter $\delta_a=2^{-R_a-2}$.
In particular when the encoding is polynomial, $q\le 2^{(1-\epsilon)n}$ and $R_a\le(1/2-\eta)\log_2 n$, the exact number of distinct accepting inputs is computable in $2^{n-\Omega_\epsilon(n2^{-R_a})}$ time and polynomial space.
\end{corollary}

\begin{proof}
Step 1 (a typed circuit for the number of parses).
Take one binary group for each variable.
Replace each literal by its typed group variable, that is, $x_i$ by $X_{i,1}$ and the negation of $x_i$ by $X_{i,0}$.
Replace OR by sum, and decomposable AND by product.
The type of a gate is the set of variables that occur below it, so the arguments of a product have disjoint types.
A sum needs arguments of equal type.
At an OR gate pad missing groups by the factors $X_{i,0}+X_{i,1}$ with two terms: an argument is multiplied by this factor for every group $i$ in the type of the gate that is missing from the type of the argument.
Both coefficients of such a factor are one, so the padding does not change the number of parses.
We call this padding smoothing.
The output is padded to full type in the same way.
Simplify the subcircuits without variables first, so that scalar ambiguity cannot explode for an empty type.
After this simplification every gate of empty type is a constant leaf, and the form is normalized.
By induction over the gates, the coefficient at an assignment is the number of accepting normalized parses.

For a syntactically read-once branching program use the same smoothing at choice nodes and multiply each decision literal by the corresponding descendant program.
In detail, every node $v$ gets a polynomial $P_v$.
The accepting sink gets one and the rejecting sink gets zero.
A choice node gets the sum of the padded polynomials of its successors.
A decision node on $x_i$ with successors $v_0$ and $v_1$ for the values $0$ and $1$ gets $X_{i,0}P_{v_0}+X_{i,1}P_{v_1}$, again after padding.
The read-once property makes that product disjoint in type, because $x_i$ labels no node below a decision node on $x_i$.
Shared subprograms need not be unfolded, since each node of the program is translated once.
The coefficient of $P_v$ at an assignment is the number of paths from $v$ to the accepting sink that follow the assignment.

Heights of these nonnegative integer counts are bounded by a polynomial in the input size and group count.
This follows from \cref{src:5.1}.
After the simplification a product either joins two gates of disjoint nonempty types or multiplies a gate by a constant leaf.
By induction over the gates, the complete formal degree of a gate of nonempty type is at most the size of its type times the number of gates below it, the gate itself included.
The complete formal degree of the output is therefore polynomially bounded, and so is the height bound of \cref{src:5.1}.

Step 2 (the cap test).
Let $f$ be the coefficient table of the typed circuit of Step 1.
For a nonnegative integer $z$ the product $z(z-1)\cdots(z-R_a)$ is nonnegative, and vanishes exactly for $0\le z\le R_a$.
The sum of this polynomial, evaluated at the entries $f(x)$, over a subcube is thus a certificate of the cap: it is zero if and only if every entry of the subcube is at most $R_a$.
The sum is an integer combination of the moments of the subcube of orders at most $R_a+1$, so the certificate uses $R_a+1$ moments.

Step 3 (the count on a subcube that passes the test).
When the sum vanishes, the accepting indicator on that subcube is the elementary inclusion-exclusion expression
\[
  \sum_{j=1}^{R_a}(-1)^{j+1}\binom{z}{j}
\]
at $z=f(x)$.
Indeed, for an integer $0\le z\le R_a$ the binomial coefficients with $j>z$ vanish, and the alternating sum $\sum_{j=0}^{z}(-1)^j\binom zj$ is one for $z=0$ and zero for $z\ge 1$.
Each $\binom zj=z(z-1)\cdots(z-j+1)/j!$ is a polynomial of degree $j$ in $z$.
Compute the weighted sum of the indicator by moments of order at most $R_a$ and exact final divisions by factorials.

Step 4 (recursion).
On failure of the cap test use the same recursion over the exceptional assignments as in \cref{src:13.3}.
A subcube fails only if it contains an assignment with more than $R_a$ accepting parses, so the count of visited nodes in that proof applies without change.
All moments are mixed moments of at most $R_a+1$ DAGs, and for $j\le R_a+1$ the exponent of \cref{src:13.1} on $n-i$ groups is at most $(1-2^{-R_a-2})(n-i)$.
This gives the claimed constants.
In the regime of the last assertion $n-\log_2 Q_*\ge\epsilon n-1$, and the overhead $O(R_a^22^{R_a}\log n)$ is of smaller order than $\delta_a\epsilon n$ because $2^{R_a}\le n^{1/2-\eta}$.
\end{proof}

\begin{remark}\label{src:13.2:rem2}
The result addresses a model that is intrinsically different from deterministic read-once counting.
Even two deterministic branching programs with different variable orders, joined by one nondeterministic OR, can encode a hard problem of counting distinct accepting inputs.
To see this, take a CNF and introduce one bit for each occurrence of a variable.
One ordered program checks the clauses and reads the bits in the order of the occurrences.
A second ordered program checks that all copies of each original variable agree and reads the bits in the order of the variables.
The intersection of the two sets of accepting inputs counts the original satisfying assignments.
Their union has ambiguity at most two, and its size determines the size of the intersection, because the number of accepting inputs of each single program is easy to compute.
This is an observation about the hardness of counting.
It is not a lower bound on time in terms of the inflated number of occurrence bits.
\end{remark}

\subsection{Tables with a separated integer factorization}\label{sec:src:13.3}

The algorithm of \cref{src:13.1} pays exponentially in the moment order, and this limits \cref{src:13.3} to about $\tfrac14\log_2 n$ values.
If a table has a separated integer factorization, there is no need to decompose it further, and much larger alphabets can be handled.

Split the $n$ input bits into two halves and write an assignment as a pair $(a,b)$.
A separated integer factorization of width $w$ of the table $f$ is an expression
\[
  f(a,b)=\sum_{i=1}^{w}U_i(a)V_i(b)
\]
with integer factors $U_i(a)$ and $V_i(b)$.
If we regard the table as a matrix with rows indexed by $a$ and columns indexed by $b$, this writes the matrix as the product of an integer matrix with $w$ columns and an integer matrix with $w$ rows.
In this subsection weights are called separable when they have the form $w_A(a)w_B(b)$, with integer weights $w_A$ on the first half and $w_B$ on the second half.
For a multi-index $\alpha=(\alpha_1,\dots,\alpha_w)$ of nonnegative integers we write $\abs{\alpha}=\sum_i\alpha_i$ and
\[
  U(a)^\alpha=\prod_{i=1}^{w}U_i(a)^{\alpha_i},\qquad V(b)^\alpha=\prod_{i=1}^{w}V_i(b)^{\alpha_i},\qquad \binom{j}{\alpha}=\frac{j!}{\prod_i\alpha_i!}.
\]
The multinomial theorem gives, for separable weights,
\begin{equation}\label{eq:src:13.1}
  \sum_{a,b}w_A(a)w_B(b)f(a,b)^j
  =\sum_{\abs{\alpha}=j}\binom{j}{\alpha}\Biggl(\sum_a w_A(a)U(a)^\alpha\Biggr)\Biggl(\sum_b w_B(b)V(b)^\alpha\Biggr).
\end{equation}
The equality concerns moments of entrywise powers of the table.
It does not concern the coefficients of an ordinary power of a polynomial.
Every term on the right is the product of a sum over the first half and a sum over the second half, so a moment costs one scan of the two half lists for each multi-index.

The assumption on the table is the one of \cref{src:13.3}: some set of at most $r$ integers contains the entries $f(a,b)$ outside at most $q$ pairs, and again $Q_*=\max(1,\min(2^n,2q))$.
The letters $L$ and $H$ denote bounds on the bit heights of the factors and of the weights.
The theorem below runs the recursion of \cref{src:13.3} with the moments \eqref{eq:src:13.1}.
The number $r$ of values can now be as large as a constant times $n/\log(w+n+2)$, and the running time is about $2^{n/2}\sqrt{Q_*}$ times the number of multi-indices.

\begin{theorem}\label{src:13.5}
For separated integer factors of bounded height and of width $w$, let $H_{2r}=\binom{w+2r}{2r}$.
On a balanced split of $n$ inputs, assume at most $q$ exceptions to an unknown alphabet of $r$ values.
Exact weighted zero counting takes at most
\[
  (n+1)\,H_{2r}\,2^{n/2}\sqrt{Q_*}\;\poly(n,w,r,L,H)
\]
bit time, in addition to the cost of generating the factors (or the cost of storing supplied lists).
With polynomial widths and heights, $q\le 2^{(1-\epsilon)n}$ permits $r\le c_\epsilon n/\log(w+n+2)$ and time $2^{(1-\epsilon/4)n}\poly(n,w,r,L,H)$, for sufficiently small $c_\epsilon>0$.
\end{theorem}

\begin{proof}
Step 1 (one node).
Evaluate \eqref{eq:src:13.1} for all orders through $2r$, streaming the multi-indices.
Their total number is $H_{2r}$, the number of multi-indices $\alpha$ with $\abs{\alpha}\le 2r$.
Each term needs a scan of the two half lists.
Integer heights grow at most linearly with the moment order and the given factor heights, plus the lengths of the multinomial coefficient and of the sums.
Learn the alphabet and count exactly by \cref{src:13.2}.

Step 2 (recursion).
If the cap fails, split on a bit of the larger remaining half, alternating so that the free half lengths differ by at most one.
A node at depth $i$ has $n-i$ free bits, and each of its two half lists has at most $2^{(n-i)/2+1/2}$ entries.
Each node at depth $i$ therefore needs time at most $H_{2r}2^{(n-i)/2+O(1)}$ times the charged polynomial.

Step 3 (total time).
As in the proof of \cref{src:13.3}, a failed node contains an exception, and at most $\min(2^i,Q_*)$ nodes are visited at depth $i$.
The node count gives
\[
  \min(2^i,Q_*)\,2^{-i/2}\le\sqrt{Q_*}\,,
\]
because the left side is $2^{i/2}$ when $2^i\le Q_*$ and is less than $Q_*/\sqrt{Q_*}$ otherwise.
Summing over the $n+1$ depths gives the assertion.

Step 4 (the stated regime).
Let $q\le 2^{(1-\epsilon)n}$.
Then $2^{n/2}\sqrt{Q_*}\le 2^{(1-\epsilon/2)n+1/2}$.
The binomial coefficient bound gives $\log H_{2r}\le\epsilon n/4+O(\log n)$ in the stated regime.
Indeed $H_{2r}\le(w+2r)^{2r}$, and for $r\le c_\epsilon n/\log(w+n+2)$ with $c_\epsilon\le\epsilon/8$ we have $2r\le n$ and $2r\log(w+2r)\le 2c_\epsilon n\le\epsilon n/4$.
\end{proof}

\begin{remark}\label{src:13.3:rem1}
The method extends in two directions.

Firstly, an implicit domain given by bilinear parity conditions can be imposed on \eqref{eq:src:13.1}.
By this we mean that the pairs $(a,b)$ are restricted to the common zeros of bilinear conditions over $\F_2$ of the kind studied in \cref{sec:src:6}.
To impose the domain, each product of half sums in \eqref{eq:src:13.1} is replaced by the corresponding weighted exact count from \cref{src:6.3}.
This costs the product of the number of moments and the cost of the bucket counts.
On sufficiently large remaining subcubes the same estimate for the exceptional assignments gives a saving of order $n/\log n$ for $r\le c'_\epsilon n/\log^2 n$ and the above promise on exceptions.
The rule for stopping when the remaining dimension becomes too small for rectangular matrix multiplication, and the proof of this saving, are given in \cref{app:PJ:stopping}.

Secondly, several joint integer predicates can be encoded by positional weights in one table.
To count the pairs at which several integer tables vanish at the same time, one forms their combination with the powers of a base as coefficients.
A base strictly larger than twice the coefficient magnitude prevents lower positions from canceling a nonzero highest digit, so the combination vanishes only where all the tables vanish.
The relevant alphabet is then the joint alphabet of the tuple of tables, and not the individual alphabets.
\end{remark}

\subsection{A limit on what consecutive moments determine}\label{sec:src:13.4}

\Cref{src:13.2} uses the moments through order $2r$ to certify that a table has at most $r$ values.
One can ask whether fewer moments would do.
The proposition below answers this for the consecutive moments of low order.
With the moments through order $2r-1$ the cap cannot be certified, and with the moments through order $2r-2$ the zero mass is not determined even when the cap is promised.
The examples are nonnegative tables with a separated integer factorization of bounded width, as in \cref{sec:src:13.3}.

\begin{proposition}\label{src:13.6}
Even for nonnegative integer tables of bounded separated width, moments through order $2r-2$ do not determine the zero mass under a promise of at most $r$ distinct values.
Moments through $2r-1$ do not certify the cap when it is not promised.
\end{proposition}

\begin{proof}
In this proof $m$ denotes a positive integer that will be $2r-1$ or $2r$.

Step 1 (two measures with equal low moments).
Consider the two measures on $\{0,\dots,m\}$ with multiplicities $\binom mj$ at even and odd $j$, respectively.
The first gives the multiplicity $\binom mj$ to every even $j$ and nothing to the odd ones, and the second does the opposite.
Each has total mass $2^{m-1}$.
The alternating finite difference
\[
  \sum_{j=0}^{m}(-1)^j\binom mj\,p(j)
\]
of any polynomial $p$ of degree less than $m$ vanishes, so the moments of the two measures agree through order $m-1$.

Step 2 (the two cases).
For $m=2r-1$, each measure has $r$ values.
Their moments agree through order $m-1=2r-2$, while their zero masses are different: the first has mass one at zero and the second has mass zero there.
For $m=2r$ the two supports have sizes $r+1$ and $r$, and the moments agree through order $2r-1$.
So the moments through order $2r-1$ do not tell a table with $r$ values from a table with $r+1$ values.

Step 3 (tables with these values).
These measures are the value distributions of small tables with a separated integer factorization.
Start from $m-1$ free bits, choose the last bit to make the total parity even or odd, and output the Hamming weight of all $m$ bits.
The strings of $m$ bits with even parity, or with odd parity, correspond to the assignments of the $m-1$ free bits, so the value $j$ is taken $\binom mj$ times when $j$ has the chosen parity and is not taken otherwise.
The integer separated expression of this table is the sum of the two half weights plus the bit that completes the parity, and that bit can be written with the two half parities and their product.
In detail, split the free bits into halves $a$ and $b$ with Hamming weights $s(a)$, $s(b)$ and parities $\pi(a),\pi(b)\in\{0,1\}$.
The last bit is $\pi(a)+\pi(b)-2\pi(a)\pi(b)$ for even total parity, and one minus this number for odd total parity.
The table is $s(a)+s(b)$ plus the last bit.
Thus the width is bounded by an absolute constant.
\end{proof}

\begin{remark}\label{src:13.4:rem1}
\Cref{src:13.6} rules out an inference from the indicated consecutive moments of low order.
It does not rule out an arbitrary algorithm with access to the underlying circuit.
\end{remark}

\section{Boolean counting on the original input variables}\label{sec:src:6}

The algorithms of \cref{sec:src:5,sec:src:13} work with integer coefficient arrays that are given by typed arithmetic circuits.
We now turn to Boolean circuits and to the exact number of their satisfying assignments, measured in the original $n$ input bits.
Fast algorithms for counting orthogonal vectors \cite{CW16,AC19} supply useful techniques for this problem.
The usual way to bring a circuit with shared gates within their reach is to reduce it to a constraint formula with one auxiliary variable for every gate.
The assignment domain then contains the gate variables, and the reduction can destroy an improvement over $2^n$.
The algorithms of this section introduce no auxiliary variables.
They count pairs formed from the two halves of the original input.

The algorithms work with a representation over the field $\F_2$.
Split the input into two halves $a$ and $b$.
A Boolean function of $(a,b)$ has a parity representation of width $r$ if it is the sum modulo two of $r$ products of a function of $a$ with a function of $b$.
Equivalently, its truth matrix, with rows indexed by $a$ and columns indexed by $b$, has a factorization of width $r$ over $\F_2$.
The same matrix can have much larger rank over the rationals.
For example, the binary inner product function of two $m$-bit strings has rank at most $m$ over $\F_2$, while its sign matrix, whose entries are $1$ and $-1$ according to the value of the function, has rank $2^m$ over $\Q$.
We exploit the separated representation over the finite field directly, but we recover the exact integer number of common solutions.

Counting a conjunction is not a matter of counting each of its constraints separately.
The main result, \cref{src:6.2}, therefore takes many bilinear conditions over $\F_2$ at once and returns the number of pairs $(a,b)$ that satisfy all of them.
Both the widths of the conditions and their number may be polynomial, and no independence between the conditions is assumed.
The count comes from one product of two thin rectangular matrices, for which we import a bound from \cite{AC19}.
The same matrix product gives the counts for all pairs of small buckets of rows and columns, and with them all row and column marginals; this is \cref{src:6.3}.
The later subsections use these counts in two ways.
\Cref{src:6.4} builds a parity representation of a circuit gate by gate and branches only at gates whose rank is too large.
\Cref{src:6.5,src:6.6} complete a truth matrix that is specified on a part of its entries only.
These algorithms do not turn arbitrary Circuit-SAT into a problem of low width.
Each saving depends on a rank, on a number of regions or on a hypothesis about domains that is measured on the instance, and each statement says which.

\subsection{A joint count from a parity representation}\label{sec:src:6.1}

This subsection fixes the form of the input and proves the counting theorem.
The input is a pair of lists together with a family of bilinear conditions over $\F_2$, and the output is the number of pairs that satisfy all the conditions.

Write the input as $(a,b)$, with $a$ and $b$ in lists $A$ and $B$ of binary strings.
The lists may contain repetitions and need not exhaust their respective half cubes.
There are $h$ conditions.
The $j$th condition has separated binary factors: a vector $u_j(a)\in\F_2^{r_j}$ for each entry $a$ of $A$ and a vector $v_j(b)\in\F_2^{r_j}$ for each entry $b$ of $B$.
The two families have the common width $r_j$.
The condition asks that
\[
  g_j(a,b)=u_j(a)^{T}v_j(b)=0\quad\text{in }\F_2 .
\]
Let $v=\sum_j r_j$ be the total width.
In \cref{sec:src:6.1,sec:src:6.2} the letter $v$ without an index denotes this number, and the factors $v_j(b)$ carry their index.

\begin{definition}\label{src:6.1:def1}
The joint zero count of the $h$ conditions on $A\times B$ is the integer number of pairs $(a,b)$, with $a$ in $A$ and $b$ in $B$, such that $g_j(a,b)=0$ for every $j$.
A list entry that is repeated is counted as often as it occurs.
For integer weights $w_A$ on $A$ and $w_B$ on $B$, the weighted joint zero count is the sum of $w_A(a)w_B(b)$ over these pairs.
We call weights of this product form separable.
\end{definition}

The goal is the integer number of pairs satisfying all $h$ conditions, and not its residue modulo two.
The input consists of the factor lists, that is, of the vectors $u_j(a)$ and $v_j(b)$ for all list entries.
They may be explicit arrays, or they may be generated by local Boolean DAGs, where we call a DAG local if it reads one half of the input only.
In the second case the DAGs are evaluated on the two lists first, at their own cost.

\begin{example}\label{src:6.1:ex1}
Let $A=B=\{0,1\}^m$, and suppose that a Boolean function $C$ of $n=2m$ bits is written as
\[
  C(a,b)=\bigoplus_{i=1}^{r}C_i(a)D_i(b)
\]
with Boolean functions $C_i$ and $D_i$ of one half each.
Take the single condition with factors $u_1(a)=(C_1(a),\dots,C_r(a))$ and $v_1(b)=(D_1(b),\dots,D_r(b))$.
Then $h=1$ and $v=r$.
The joint zero count is the number of inputs with $C(a,b)=0$, and $2^n$ minus this count is the number of satisfying assignments of $C$.
With a second condition of the same form for a function $C'$, the joint zero count is the number of inputs at which $C$ and $C'$ both vanish.
\end{example}

The algorithm multiplies two thin rectangular matrices, one with few columns and one with few rows.
We import the following bound for this step.

\begin{theorem}[{\cite[Theorem A.2]{AC19}}]\label{src:6.1}
For every field, two matrices of dimensions $G\times G^{0.172}$ and $G^{0.172}\times G$ can be multiplied using $G^2\polylog(G)$ field operations.
\end{theorem}

The next theorem is the exact Boolean counting theorem to which later sections refer.
It computes the joint zero count in time $2^{n-2\tau}$, up to polynomial factors and a term of lower order, where $\tau$ is $m$ divided by a constant multiple of the logarithm of the total width plus the number of conditions.
For polynomial total width the saving in the exponent is of order $n/\log n$.

\begin{headline}
\begin{theorem}\label{src:6.2}
Let $n=2m$, let $A$ and $B$ be lists of binary strings with $\abs{A},\abs{B}\le 2^m$, and let $h$ conditions of total width $v$ be given on $A\times B$, where $h\le n^{O(1)}$ and $\log_2(v+2)=o(n/\log n)$.
Given the factor lists, their joint zero count is computable deterministically in bit time
\[
  2^{n-2\tau}\poly(n)+2^{m+m/20+o(m)},\qquad
  \tau=\left\lfloor\frac{m}{1024\log_2(v+h+2)}\right\rfloor .
\]
In particular, polynomial total width gives time $2^{n-\Omega(n/\log n)}$.
The same bound, up to polynomial factors, holds for separable signed weights of polynomial bit length.
All work is on the original input lists.
\end{theorem}
\end{headline}

We spell out the model of this theorem, since later sections rely on it.
Firstly, the input is the pair of factor lists, and the bound counts bit operations of a deterministic algorithm on this input.
If the factors are generated by local DAGs, the time to evaluate the DAGs on the lists is added to the bound.
Secondly, the output is the integer count itself, and it is exact.
The weighted form returns the exact weighted count.
Thirdly, the domain of the count is the set of pairs of entries of the two original lists.
No variable is added for a gate or for a condition, and the algorithm never enumerates the $2^h$ possible vectors of values of the conditions.
The hypotheses on $h$ and $v$ are asymptotic, and the statement concerns families of instances of growing length $n$.
Polynomial total width means $v\le n^{O(1)}$, and then $\tau$ is of order $n/\log n$.

The proof has three ingredients.
The lists are cut into buckets of $2^\tau$ entries, and the count is found for all pairs of buckets at once.
For one pair of buckets we need the number of pairs $(a,b)$ at which the vector $g(a,b)\in\F_2^h$ of all condition values is zero.
The first ingredient replaces this test of $h$ bits by tests of a single bit.
For a seed taken from a small explicit family, the seed defines a vector $\lambda\in\F_2^h$, and we look at the parity $\lambda\cdot g(a,b)$.
It is zero for every seed when $g(a,b)=0$, and it is one for close to half of the seeds when $g(a,b)\neq 0$.
The number of triples of a pair and a seed with odd parity therefore determines the number of joint zeros in the bucket pair after rounding, provided the buckets are small enough for the accumulated error to stay below one.
The second ingredient is a fixed polynomial that turns the parity of an integer into the integer $0$ or $1$ modulo a large power of two.
With it, the number of triples becomes the value of one polynomial $G$ in the factor coordinates, summed over the bucket pair.
The third ingredient is that every monomial of $G$ is the product of a function of $a$ and a function of $b$.
The sums over all bucket pairs then form one product of two thin matrices whose inner dimension is the number of monomials of $G$, and \cref{src:6.1} applies.
The parameter $\tau$ is chosen so that this number of monomials is small enough.

\begin{proof}[Proof of \cref{src:6.2}]
Partition each list into buckets of size at most $b_0=2^\tau$, by cutting it into consecutive blocks of $b_0$ entries with a possibly shorter last block.
We recover the exact count separately for every pair of buckets, without inspecting all $b_0^2$ pairs in a pair of buckets.
For a bucket $I$ of $A$ and a bucket $J$ of $B$, let $Z_{IJ}$ be the number of pairs $(a,b)$ with $a$ in $I$ and $b$ in $J$ that satisfy all $h$ conditions.
The joint zero count is the sum of the numbers $Z_{IJ}$.
Write $g(a,b)=(g_1(a,b),\dots,g_h(a,b))\in\F_2^h$.
The construction has three steps, and a fourth step treats weights and odd lengths.

Step 1 (a small-bias sum with a rounding margin).
Put $q=2^u>4hb_0^2$, choosing the least such power of two, and take $K=\F_q$ with a fixed nonzero $\F_2$-linear functional $\ell\colon K\to\F_2$.
A seed is a pair $(c,z)$ of elements of $K$.
For each $c,z\in K$, define
\[
  \lambda_j(c,z)=\ell(cz^{j-1}),\qquad 1\le j\le h,
\]
and let $\lambda(c,z)\in\F_2^h$ be the vector with these coordinates.
For $w\in\F_2^h$, orthogonality in $c$ gives the exact identity
\begin{equation}\label{eq:S11:orth}
  q^{-2}\sum_{c,z}(-1)^{\lambda(c,z)\cdot w}=q^{-1}\,\#\Bigl\{z:\sum\nolimits_j w_jz^{j-1}=0\Bigr\}.
\end{equation}
Indeed $\lambda(c,z)\cdot w=\ell\bigl(c\sum_j w_jz^{j-1}\bigr)$ by the linearity of $\ell$.
For $y\in K$ the sum $\sum_c(-1)^{\ell(cy)}$ equals $q$ when $y=0$, and it equals zero when $y\neq 0$, because $c\mapsto\ell(cy)$ is then a nonzero linear functional on $K$.
The right side of \eqref{eq:S11:orth} is one for $w=0$, and is between zero and $(h-1)/q$ otherwise, since a nonzero polynomial of degree at most $h-1$ has at most $h-1$ roots in $K$.
A family of vectors $\lambda$ with this property is called a small-bias family.

For a pair of buckets $I,J$, let $Z_{IJ}$ be the desired integer as above, and let $C_{IJ}$ be the number of triples $(a,b,(c,z))$ in the bucket pair and seed space for which $\lambda(c,z)\cdot g(a,b)=1$.
It follows that
\begin{equation}\label{eq:src:6.1}
  Z_{IJ}=\left\lfloor\frac{q^2\abs{I}\abs{J}-2C_{IJ}}{q^2}\right\rfloor .
\end{equation}
To see this, fix a pair $(a,b)$.
The sum $\sum_{c,z}(-1)^{\lambda(c,z)\cdot g(a,b)}$ equals $q^2$ minus twice the number of seeds with $\lambda(c,z)\cdot g(a,b)=1$.
Summing over the bucket pair gives $q^2\abs{I}\abs{J}-2C_{IJ}$.
By \eqref{eq:S11:orth}, a pair with $g(a,b)=0$ contributes $q^2$ to this sum, and every other pair contributes between $0$ and $q(h-1)$.
Hence, before flooring, the expression in \eqref{eq:src:6.1} equals $Z_{IJ}$ plus a number in $[0,b_0^2(h-1)/q]$, an interval of length less than $1/4$.
This rounding is deterministic; all seeds are used.

Step 2 (lifting parity to integer precision).
For $L\ge 1$, the polynomial
\begin{equation}\label{eq:S11:FL}
  F_L(X)=1-(1-X)^L\sum_{i=0}^{L-1}\binom{L+i-1}{i}X^i
\end{equation}
has degree at most $2L-1$.
Its terms of low degree vanish by the identity for the truncated series of $(1-X)^{-L}$.
The sum in \eqref{eq:S11:FL} consists of the terms of degree less than $L$ of the series $(1-X)^{-L}=\sum_{i\ge 0}\binom{L+i-1}{i}X^i$, so its product with $(1-X)^L$ is congruent to $1$ modulo $X^L$.
Hence $X^L\mid F_L(X)$ and $(1-X)^L\mid 1-F_L(X)$, with quotients in $\Z[X]$.
For an integer $x$, the value $F_L(x)$ modulo $2^L$ is the indicator that $x$ is odd.
If $x$ is even, then $2^L$ divides $x^L$, which divides $F_L(x)$.
If $x$ is odd, then $2^L$ divides $(1-x)^L$, which divides $1-F_L(x)$.
A polynomial of this kind is called modulus-amplifying.
Take $L=2u+2\tau+1$, so $C_{IJ}\le q^2b_0^2<2^L$.

Concatenate the factor coordinates of all conditions into $U_i(a)$ and $V_i(b)$, indexed by $1\le i\le v$, and let $j(i)$ denote their condition.
We call these coordinates features.
With this notation $g_j(a,b)=\sum_{i:\,j(i)=j}U_i(a)V_i(b)$.
Over $\Z/2^L\Z$ construct the single polynomial
\begin{equation}\label{eq:S11:G}
  G(X)=\sum_{c,z\in K}F_L\Biggl(\sum_{i=1}^{v}\lambda_{j(i)}(c,z)X_i\Biggr)
\end{equation}
in the variables $X=(X_1,\dots,X_v)$, where the bits $\lambda_j(c,z)$ are read as the integers $0$ and $1$.
Here $X_i$ will be evaluated only on the bit $U_i(a)V_i(b)$, read as an integer in the same way.
At this point the argument of $F_L$ is an integer whose parity is $\lambda(c,z)\cdot g(a,b)$.
The term of the seed $(c,z)$ is therefore $1$ modulo $2^L$ if $\lambda(c,z)\cdot g(a,b)=1$ and $0$ otherwise, and the value of $G$ is the number of seeds with $\lambda(c,z)\cdot g(a,b)=1$, modulo $2^L$.
One may reduce powers of feature bits accordingly: a power $X_i^e$ with $e\ge 1$ may be replaced by $X_i$, since $X_i$ takes the values $0$ and $1$ only.
Each monomial separates across the input split.
Writing $G=\sum_\alpha c_\alpha X^\alpha$, the value of $X^\alpha$ at the pair $(a,b)$ is $U(a)^\alpha V(b)^\alpha$, where $U(a)^\alpha=\prod_i U_i(a)^{\alpha_i}$ and $V(b)^\alpha=\prod_i V_i(b)^{\alpha_i}$.
Consequently the two thin matrices
\begin{align*}
  X'_{I,\alpha}&=c_\alpha\sum_{a\in I}U(a)^\alpha ,\\
  Y'_{\alpha,J}&=\sum_{b\in J}V(b)^\alpha ,
\end{align*}
whose rows and columns are indexed by the buckets $I$ of $A$, the monomials $\alpha$ of $G$ and the buckets $J$ of $B$, have product $C_{IJ}$ modulo $2^L$.
Since $0\le C_{IJ}<2^L$, the canonical integer representative of an entry of the product is the exact count of seed triples.
Formula \eqref{eq:src:6.1} finishes the computation.
The order of events matters here.
The sum over the seeds is performed on the coefficients of the polynomial, before the large matrix multiplication.
There is no enumeration of the $2^h$ possible residual vectors $g(a,b)$.

Step 3 (charging the computation).
We have $u=2\tau+O(\log(h+2))$, because $q$ is the least power of two above $4hb_0^2$.
The degree of $G$ is at most $D=2L-1=12\tau+O(\log(h+2))$.
The number $H$ of monomials is at most $(v+1)^{D+1}$, so $\log H<m/20$ eventually.
Indeed
\[
  \log_2 H\le (D+1)\log_2(v+1)\le 12\tau\log_2(v+1)+O\bigl(\log(h+2)\log(v+2)\bigr).
\]
The first term is at most $12m/1024$ by the choice of $\tau$, and the second term is $o(m)$ because $h\le n^{O(1)}$ and $\log_2(v+2)=o(n/\log n)$.
The following work precedes the matrix multiplication.
The field $K$ is constructed deterministically, for example by exhaustive testing of binary polynomials for irreducibility.
The polynomial $G$ is expanded over the $q^2$ seeds, with its monomials kept in a dictionary.
The factors are evaluated and summed over the buckets to form the two matrices.
Together these cost at most
\begin{equation}\label{eq:S11:prep}
  \poly(n,v,h,D,L)\bigl(q^2H^2+2^m(H+v)\bigr)\le 2^{m+m/20+o(m)} .
\end{equation}
The exponent margin follows from $12/1024<1/20$ and the assumed bound on $\log v$.
In detail, $q^2\le 64h^22^{4\tau}\le 2^{m/256+o(m)}$ and $H^2<2^{m/10}$, so the first summand is smaller than the second, and a polynomial in $v$ is $2^{o(m)}$.

The outer matrix dimension is at most $G_0=2^{m-\tau}$, which bounds the number of buckets of a list.
The inner dimension $H$ is less than $G_0^{0.172}$, since $\log_2 H<m/20$ and $\tau\le m/1024$.
Multiplication is initially needed over a composite modulus, so one must not apply the field theorem, \cref{src:6.1}, directly there.
Lift the matrix entries to canonical integers in $[0,2^L)$.
Each product entry is a sum of $H$ products of two such integers, so it has at most $2L+\lceil\log_2 H\rceil+1=O(n)$ bits.
Use enough distinct small primes that their product exceeds this bound on the integer magnitude.
Elementary deterministic sieving and the lower bound for the product of the primes below a given number suffice for this, with polynomial preprocessing.
Apply \cref{src:6.1} over each prime field, with the matrices padded to the dimensions $G_0\times G_0^{0.172}$ and $G_0^{0.172}\times G_0$, and reconstruct the integer product by the Chinese remainder theorem.
This costs $G_0^2\poly(n)$ bit operations, and $G_0^2=2^{n-2\tau}$.
Polynomial factors in the possibly larger width were charged in the earlier preprocessing \eqref{eq:S11:prep}, and not here.
Reduce the integer product modulo $2^L$ to obtain the numbers $C_{IJ}$, and sum \eqref{eq:src:6.1} over the pairs of buckets.
Empty constraint lists and the finitely many input lengths below the threshold of the asymptotic estimates are handled directly.

For polynomial total width, $\tau$ is of order $n/\log n$, and the second term $2^{m+m/20+o(m)}=2^{21n/40+o(n)}$ of the bound is smaller than the first.

Step 4 (weights and odd lengths).
For signed integer weights $w_A(a)w_B(b)$, decompose the two weights into signed binary digits.
For each digit pair and sign, count the corresponding sublists and recombine with signed powers of two.
The number of calls and the final arithmetic are polynomial in the charged weight lengths.
Rational weights reduce to integer weights by clearing denominators.
Odd input lengths can be padded by one unused bit, with the count corrected accordingly.
\end{proof}

\begin{remark}\label{src:6.1:rem1}
The small-bias and modulus-amplification ingredients are classical.
The precedent in exact counting of orthogonal vectors is particularly close \cite{CW16,AC19}.
The advance here is the joint interface: many correlated binary bilinear constraints, with features computed by arbitrary local shared circuits, are charged together.
For CNF formulas of fixed width the specialist algorithms in \cite{CW16} already give a stronger saving.
\Cref{src:6.2} does not purport to replace those algorithms or to improve the exponent of rectangular matrix multiplication.
\end{remark}

\subsection{Rectangles and marginal counts}\label{sec:src:6.2}

A single count loses information that we need if we wish to learn a representation and not only to test one.
We will frequently need the number of feasible columns adjacent to every row, or to every pair of small buckets.
In particular we will want to change which rows and columns are active while keeping their indexing fixed.
The proof of \cref{src:6.2} already computes a count for every pair of buckets, and this subsection states what it gives when it is run on lists of arbitrary sizes.

We regard $A\times B$ as a matrix whose rows are indexed by the entries of $A$ and whose columns are indexed by the entries of $B$.
A pair $(a,b)$ is feasible if it satisfies all conditions, and in this case the column $b$ is called adjacent to the row $a$.
The row marginal of $a$ is the number of feasible pairs in its row, and column marginals are defined in the same way.
From now on we also call the bilinear forms $g_j$ residuals.
In the applications below a residual is the difference between a candidate representation and a required value, and the condition says that this difference vanishes.

The lists now have sizes $P=\abs{A}$ and $Q=\abs{B}$, and the bounds are stated in terms of $P$ and $Q$.
The numbers $v_*$ and $h_*$ are upper bounds, polynomial in $n$, on the total width and on the number of residuals.
They are fixed in advance, so that residuals can be appended from one call to the next without changing the parameters.
The buckets are static: each list is cut once into consecutive buckets of $b_0$ entries, and the buckets keep their place in all calls.
An active subset is any set of list entries.
Entries that are not active are ignored by a count, but they keep their index and their bucket.

The theorem computes the counts for all pairs of buckets in time $PQ/b_0^2$ up to polynomial factors, which is a saving of the factor $b_0^2$ over the inspection of all pairs.
Counts for all pairs of a single row and a bucket of columns cost $PQ/b_0$.

\begin{theorem}\label{src:6.3}
Suppose $P=\abs{A}$, $Q=\abs{B}$ and both are at least $2^d$, where $d\gg\log^2(n+v_*+h_*+2)$; here $v_*,h_*$ are polynomial upper bounds on the width and number of residuals.
Let $\tau=\lfloor d/(1024\log_2(n+v_*+h_*+2))\rfloor$ and $b_0=2^\tau$.
Partition the two full lists into consecutive static buckets of size $b_0$ (except possibly the last bucket), and allow arbitrary active subsets within these buckets.
Then the counts for all Cartesian pairs of buckets take $PQ/b_0^2\,\poly(n,v_*,h_*)$ bit time.
With singleton rows and bucketed columns the bound is $PQ/b_0\,\poly(n,v_*,h_*)$.
These are also space bounds, and yield all row or column marginals.
\end{theorem}

Here the count for a pair $(I,J)$, with $I$ a bucket of $A$ and $J$ a bucket of $B$, is the number of feasible pairs $(a,b)$ with $a$ active in $I$ and $b$ active in $J$.
With singleton rows, every row is a bucket of its own.

\begin{proof}
Use the polynomial $G$ from the proof of \cref{src:6.2}, with the new $b_0$ and with $h_*$ and $v_*$ in place of $h$ and $v$.
Activation changes only the two feature sums and the bucket sizes.
The sums that define $X'_{I,\alpha}$ and $Y'_{\alpha,J}$ run over the active entries of the buckets, and $\abs{I}\abs{J}$ in \eqref{eq:src:6.1} becomes the number of active pairs.
An active bucket pair has at most $b_0^2$ pairs, so the rounding margin is the same.

Step 1 (dimensions).
Both bucketed outer dimensions are at least the original side sizes divided by $b_0$, up to rounding, so they are at least $2^{d-\tau}$.
The monomial dimension $H$ is less than $2^{d/20}$.
As in the proof of \cref{src:6.2},
\[
  \log_2 H\le 12\tau\log_2(v_*+1)+O\bigl(\log(h_*+2)\log(v_*+2)\bigr),
\]
where the first term is at most $12d/1024$ and the second is $o(d)$ by the hypothesis on $d$.
Hence $H$ satisfies the requirement of rectangular multiplication in \cref{src:6.1} for the smaller axis, because $d/20<0.172\,(d-\tau)$.
Split the larger axis into blocks of the smaller length and multiply block by block, padding its last block.
The field operation count is the product of the outer dimensions times a polynomial in $n$.

Step 2 (preprocessing).
The Chinese remainder theorem, the construction of the seeds and the evaluation of the features are paid for as before.
The preprocessing
\[
  \poly(n,v_*,h_*)\bigl((P+Q)(H+v_*)+q^2H^2\bigr)
\]
is absorbed because both $P,Q\ge 2^d$ and $H\le 2^{d/20}$.

Step 3 (singleton rows and marginals).
Leaving rows as singletons gives the second bound: the outer dimensions are then $P$ and the number of column buckets.
Sum along the column buckets to recover each row marginal.
Column marginals are obtained in the same way with the roles of the two lists exchanged.
The counts are exact integers, including zero for an empty active subset.
The tables of counts are stored, and their sizes are within the stated bounds.
\end{proof}

\begin{remark}\label{src:6.2:rem1}
Three operations built on these counts are used below.
Firstly, an appended residual detects disagreement of any two supplied candidates of low width.
The sum modulo two of the two candidates is a bilinear form whose factors are the concatenated factors of the candidates, and the candidates agree on the feasible pairs if and only if appending this form as a residual does not change the count.
Secondly, a positive count permits a witness search by fixing index bits, in only a polynomial number of additional calls.
Thirdly, sparse observed pairs can be reported: enumerate original pairs inside nonempty bucket pairs only, at cost
\[
  \poly(n,v_*,h_*)\bigl(PQ/b_0^2+\abs{E}b_0^2+P+Q\bigr)
\]
for a feasible set $E$.
These operations are the basis of the repair algorithms of \cref{sec:src:6.4,sec:src:6.5}.
\end{remark}

\subsection{Compiling a shared gate DAG}\label{sec:src:6.3}

So far the factors were given.
We now allow them to be unknown, and ask whether they can be constructed while the circuit itself is processed, instead of postulating a small representation of the output.
The answer of this subsection is a procedure that carries a factorization from gate to gate as long as the ranks stay below a chosen cap, and that branches on the value of a gate when the cap is exceeded.
The branches cut the input cube into regions, and the joint count of \cref{src:6.2} is applied to each region.

Fix a balanced split of the $n$ input bits into halves $a$ and $b$, and let $A$ and $B$ be the full half cubes.
The circuit is a DAG of fan-in two over the gates XOR, AND and NOT, with $s$ gates, and a gate may feed any number of later gates.
The truth matrix of a gate is the matrix over $\F_2$ with rows indexed by $a$ and columns indexed by $b$ whose entry at $(a,b)$ is the value of the gate on the input $(a,b)$.
A factorization of width $c$ of a matrix $M$ of this shape is a pair of matrices $U$ and $V$ with $c$ columns each, with rows indexed by $a$ and by $b$ respectively, such that $M=UV^{T}$.
In the language of \cref{sec:src:6.1}, the rows of $U$ and $V$ are the separated factors of the bilinear form $M(a,b)$.
The least possible width is the rank of $M$ over $\F_2$.

The procedure goes through the gates in topological order and builds for each gate a factorization from the factorizations of its arguments.
The truth matrices of input bits and constants have rank at most one, and rank at most two following any fixed affine recoding.
XOR concatenates factor columns, NOT adds an all-one column, and AND uses pairwise entrywise products of the columns on each side.
These rules are the identities
\[
  UV^{T}+U'V'^{T}=[\,U\ U'\,][\,V\ V'\,]^{T},\qquad
  \Bigl(\sum_i U_iV_i^{T}\Bigr)\circ\Bigl(\sum_k U'_k{V'_k}^{T}\Bigr)=\sum_{i,k}(U_i\circ U'_k)(V_i\circ V'_k)^{T},
\]
where $U_i$ denotes the $i$th column of $U$ and $\circ$ is the entrywise product, together with the fact that the all-one matrix is the product of an all-one column with an all-one row.
We call the factorization that the rules produce for a gate $g$ its candidate, and we write $M_g$ for the matrix that the candidate represents.
A numerical rank cap $R$ is fixed in advance.
The candidate is compressed to a factorization whose width equals its rank, and it is retained if this width is at most $R$.
Otherwise the procedure branches on the value $\gamma\in\{0,1\}$ of the gate.
In the branch $\gamma$ it stores the residual $M_g+\gamma$, and it continues with the constant $\gamma$ in place of the gate.
We call this replacement a substitution.
The condition that the residual vanishes says that the candidate takes the value $\gamma$.
The branches form a binary search tree.
The region of a node of the tree is the set of pairs $(a,b)$ at which all residuals stored on the path to the node vanish, and the regions of the leaves are the final regions.

The lemma says what this procedure costs.
Its first part is the case without branching, and the other two parts bound the number of joint counts in terms of the branching that occurs.

\begin{lemma}\label{src:6.4}
On a fixed balanced input split, process an arbitrary DAG of fan-in two over XOR, AND and NOT with $s$ gates and a numerical rank cap $R$.
\begin{enumerate}[label=(\roman*)]
\item If every intermediate truth matrix has rank at most $R$ over $\F_2$, exact factorization and decision take $2^{n/2}\poly(s,n,R)$ time.
\item In general an exact count uses at most $O(s)2^{h_*}$ calls of the joint count with total width $O(s(R+1)^2)$, where $h_*$ is the largest number of substitutions of gates over the cap on one path of the resulting search.
\item With exact feasibility pruning the factor $2^{h_*}$ can be replaced by the number $\mathcal{L}$ of nonempty final feasible regions.
\end{enumerate}
Thus the saving from \cref{src:6.2} survives whenever the charged region count is sufficiently smaller than its reciprocal exponential saving.
\end{lemma}

The saving of \cref{src:6.2} is the factor $2^{-2\tau}$ in its running time.
The last sentence of the lemma therefore asks that the number of regions that are counted stay well below $2^{2\tau}$.
Feasibility pruning means that a region is tested for emptiness as soon as it is created and is discarded when it is empty.
The number $h_*$ of the lemma also bounds the number of residuals that accumulate on a path of the search, apart from the output condition, and this is the role that $h_*$ has in \cref{src:6.3}.

\begin{proof}
Step 1 (the rules are exact).
The three rules express the truth matrix of a gate through the truth matrices of its arguments.
In particular these operations preserve their Boolean semantics even with reconvergence, that is, when a gate is used by several later gates.

Step 2 (compression).
A candidate $UV^{T}$ of width $c$ is compressed without loss as follows.
Choose an independent basis of the rows of $U$ and express each row's coordinates in it.
This writes $U=U_1B$, where the rows of $B$ are the chosen basis rows and $U_1$ has full column rank.
Apply the same matrix of basis rows to the right vectors, that is, replace $V$ by $V_1=VB^{T}$, so that $UV^{T}=U_1V_1^{T}$.
Then take an independent row basis for the resulting right vectors, which writes $V_1=V_2B'$, and transfer its coordinates to the left by putting $U_2=U_1B'^{T}$.
Then $UV^{T}=U_2V_2^{T}$.
The matrix $B'^{T}$ has independent columns and $U_1$ has full column rank, so $U_2$ has full column rank, and so has $V_2$.
The final two factors each have full column rank equal to the rank of $UV^{T}$.
Elementary elimination costs $O(2^{n/2}c^3)$ bit operations with polynomial indexing overhead.

Step 3 (part (i)).
If the arguments of a gate have factorizations of width at most $R$, its candidate has width at most $\max(2R,R+1,R^2)$.
Hence every gate within the cap is processed in the claimed time, with no dense output table.
If every intermediate truth matrix has rank at most $R$, no compressed candidate exceeds the cap.
The procedure then ends with a factorization of the output truth matrix whose width equals its rank, and the circuit is unsatisfiable if and only if this width is zero.

Step 4 (part (ii): the regions).
If a candidate exceeds the cap, branch on its value $\gamma\in\{0,1\}$.
Store the residual $M_g+\gamma$ and continue with the constant $\gamma$ in place of the gate.
Process both child circuits in topological order.
We claim that on the region where the previous residuals vanish, all previously retained factors agree with the original circuit, and so do the substituted constants.
This holds at the root of the search, where the region is the whole cube and nothing has been substituted.
Suppose it holds at a node, and let $g$ be the next gate whose candidate exceeds the cap.
The candidate is built by the three rules from retained factors and substituted constants, so on the region of the node it takes the true value of $g$.
The next residual splits this region into disjoint parts according to the true gate value, and in the part with value $\gamma$ the substituted constant $\gamma$ is the true value of the gate.
The claim therefore holds at both children.
This inductive invariant proves that the final regions partition the original assignment cube, and that on every final region the factorization of the output gives the true output of the circuit.

Step 5 (part (ii): the count).
For every final region, query its output condition and all accumulated residuals together using \cref{src:6.2}, then sum the counts.
The output condition is the residual formed from the factorization of the output and the constant one, which vanishes where the circuit accepts.
Every factorized residual has width at most $O((R+1)^2)$, by the bound on the width of a candidate in Step 3.
A path of the search has at most $h_*$ substitutions, so there are at most $2^{h_*}$ final regions, and each of them needs one call with at most $h_*+1\le s+1$ residuals.
This is within the stated number of calls and the stated total width.

Step 6 (part (iii): pruning).
With pruning, check the unweighted count of each child region immediately and discard exactly the empty regions.
A nonempty region is the disjoint union of the regions of its two children, so one of them is nonempty.
Each remaining branch has depth at most $s$ and contains a nonempty final descendant.
At most $\mathcal{L}$ nodes therefore remain at each depth, and including the tested empty children gives $O(s\mathcal{L})$ visited regions.

Step 7 (variants and scope).
The same argument also permits a polynomial number of designated output conditions without forming their conjunction, whose rank may be high: each designated output contributes its own residual to the joint count.
Weighted counts use unweighted feasibility and then the weighted kernel, that is, the regions are pruned by unweighted counts and the final regions are counted with the weighted form of \cref{src:6.2}.
There is no enumeration of independently guessed gate values on the entire cube.
The checked cap and the region budget are essential hypotheses of the saving.
They are not universal promises about ordinary circuits.
\end{proof}

\subsection{Incomplete truth matrices}\label{sec:src:6.4}

In the procedure of \cref{src:6.4}, a factorization that is retained on a branch has to be right only on the region of that branch.
A truth matrix of large rank may agree on the region with a matrix of small rank, and using the matrix of small rank would avoid a branching.
Finding such a matrix is a completion problem.
The entries inside the region are prescribed and the entries outside are free.
This subsection states the problem.
The two subsections after it give an algorithm for rank one and an algorithm for higher rank that works under a hypothesis.

Let the feasible region $E\subseteq A\times B$ be a conjunction of supplied separated zero predicates, that is, the set of pairs at which all residuals of a given list vanish.
On this region the required value is the separated bit $F(a,b)=p(a)^{T}q(b)$ of width $c$, with factors $p(a)$ and $q(b)$ in $\F_2^c$.
We use the parameters $P$, $Q$, $b_0$ of \cref{src:6.3}, and the residuals that occur are within the bounds $v_*$ and $h_*$ of that theorem.
Outside $E$ the factorization is unconstrained.

\begin{definition}\label{src:6.4:def1}
An observed entry is a pair $(a,b)$ of $E$ together with its required value $F(a,b)$.
We call it an observed one or an observed zero according to this value.
A completion of rank at most $\rho$ is a matrix over $\F_2$, with rows indexed by $A$ and columns indexed by $B$, that has rank at most $\rho$ and agrees with $F$ on $E$.
\end{definition}

The matrix of $F$ is itself a completion of rank at most $c$.
The problem is to find a completion of a prescribed smaller rank, or to show that none exists.
The resource that matters is the state of the feasible region.
The rank of the unrestricted truth matrix is not the relevant quantity.

\subsection{Completion in rank one}\label{sec:src:6.5}

A matrix of rank at most one over $\F_2$ has the form $u(a)v(b)$ with bits $u(a)$ and $v(b)$.
Its ones fill the rectangle formed by the rows with $u(a)=1$ and the columns with $v(b)=1$.
In this subsection $u$ and $v$ denote such bits.
For a completion of this form the observed ones force everything.
Every row and every column that contains an observed one must belong to the rectangle, and the smallest rectangle with this property is a completion unless an observed zero falls into it.

\begin{theorem}\label{src:6.5}
One can either construct a matrix of rank at most one over $\F_2$ agreeing with $F$ on $E$, or certify that no such completion exists, in time $PQ/b_0\,\poly(n,v_*,h_*)$.
The construction needs only row and column marginals and a final exact discrepancy count.
\end{theorem}

\begin{proof}
Define the bit $u(a)$ to be one if and only if some observed entry in row $a$ is one.
Define $v(b)$ symmetrically for columns.
Compute both from marginals of $E\cap\{F=1\}$.
This set is the joint zero set of the predicates of $E$ and of the residual $F+1$, so \cref{src:6.3} with singleton rows gives the number of observed ones in every row, and the same theorem with the roles of the two lists exchanged gives it in every column.

Any rank-one completion must put a one in each of these forced row and column factors.
Indeed, if $x(a)y(b)$ is a completion and $(a,b)$ is an observed one, then $x(a)=y(b)=1$.
A completion therefore equals one on the whole Cartesian product of the rows with $u(a)=1$ and the columns with $v(b)=1$.
If a specified zero lies in their Cartesian product, no rank-one completion is possible.
If none does, the product $u(a)v(b)$ agrees with every observed entry: it includes all observed ones, and no observed zero can lie in its support.
Test this by one joint count for discrepancy.
For this count, make the rows with $u(a)=1$ and the columns with $v(b)=1$ active, and count the pairs of $E$ with $F=0$ among them.
Thus the condition is necessary and sufficient.
This includes the case in which every observed entry is zero, where $u$ and $v$ vanish and the zero matrix is a completion.
The marginals cost $PQ/b_0\,\poly(n,v_*,h_*)$ and the final count costs less.
\end{proof}

\begin{remark}\label{src:6.5:rem1}
Using this test before branching in \cref{src:6.4} changes only the invariant: every retained factor need agree with the original gate on the current feasible region only.
All subsequent gate operations and residual tests preserve the invariant.
The cost of the modified algorithm is determined by the number of regions that it realizes.
It is not determined by an independent budget of one bit for every exceptional gate.
\end{remark}

\subsection{Completion in higher rank}

There is also a completion algorithm for higher rank in a measured regime.
Its hypothesis is a property of the instance that is observed while the algorithm runs, and its cost is charged in terms of what is observed.
The algorithm starts from a small part of the matrix on which the factors can be fixed, and it propagates linear equations from the known factors to their neighbors.

We look for a completion of the form $u(a)^{T}v(b)$ with a row factor $u(a)\in\F_2^r$ for every row and a column factor $v(b)\in\F_2^r$ for every column.
From here on $u$ and $v$ denote these vectors.
The factors of a completion are determined only up to a change of coordinates: for an invertible matrix $\Gamma$ over $\F_2$, the factors $\Gamma^{T}u(a)$ and $\Gamma^{-1}v(b)$ have the same products.
We call this freedom the factor gauge.
An observed invertible $r\times r$ minor fixes the factor gauge.
Such a minor consists of rows $a_1,\dots,a_r$ and columns $b_1,\dots,b_r$ such that every pair $(a_i,b_k)$ lies in $E$ and the matrix $N=(F(a_i,b_k))_{i,k}$ is invertible.
In a completion of the above form the vectors $v(b_1),\dots,v(b_r)$ are then linearly independent, and a change of coordinates turns them into the standard basis $e_1,\dots,e_r$.
So we make the column factors of the minor the standard basis and its row factors the rows of that minor.
The second choice follows from the first, because $u(a_i)^{T}e_k=N_{ik}$.

The algorithm keeps a domain for every row and for every column.
The domain is the set of vectors of $\F_2^r$ that are still possible for the factor, and it is an affine subspace or empty.
A factor is known when its domain is a single vector.
At the start the factors of the minor are known and every other domain is $\F_2^r$.
For a row $a$, an observed known neighbor is a column $b$ with known factor such that $(a,b)$ lies in $E$.
Each such neighbor gives one linear equation $u(a)^{T}v(b)=F(a,b)$ for the row factor.
All these equations together are described by the span of the vectors $(v(b),F(a,b))\in\F_2^{r+1}$ over the observed known neighbors $b$ of $a$.

\begin{definition}\label{src:6.5:def1}
A sweep is the following procedure.
Given known column factors, for each row learn the span of $(v(b),F(a,b))$ over its observed known neighbors by successive annihilator tests.
Impose the resulting linear equations on the row factor, and repeat symmetrically with rows and columns exchanged, fixing every singleton domain.
If a domain is empty, reject.
\end{definition}

The spans are learned without listing the neighbors.
Suppose that for the row $a$ a subspace $W_a$ of its span has been found, where at the beginning $W_a=0$.
The annihilator of $W_a$ is the space of vectors $y\in\F_2^{r+1}$ that are orthogonal to $W_a$, and a vector lies in $W_a$ if and only if it is orthogonal to every vector of a basis of the annihilator.
For a vector $y_a$ of such a basis, the expression $y_a\cdot(v(b),F(a,b))$ is a bilinear form in a vector that depends on $a$ and a vector that depends on $b$, of width at most $r+c$.
It is an extra separated linear residual, and it detects a neighbor outside the span: an observed known neighbor at which it equals one has its vector outside $W_a$.
An annihilator test counts, for a row $a$ and a vector $y_a$, the observed known neighbors at which this residual equals one.
All such row tests and index searches use simultaneous marginals in polynomially many calls to \cref{src:6.3}.
One call with singleton rows performs the test for all rows at once, each row with a basis vector of its own.
For a row with a positive count an index search finds a neighbor outside the span, and the vector of this neighbor is added to $W_a$.
The tests are repeated until no row has a positive count for any vector of its basis.
Empty domains correctly reject, because every completion with the fixed factors of the minor satisfies all the equations that are imposed.
The number of sweeps must be charged.

The proposition treats the case in which the sweeps determine every factor up to one bit.
The remaining choice of bits is a satisfiability problem with two literals in each clause, and it is solved within the same kind of time bound.

\begin{proposition}\label{src:6.6}
Assume the two lists have equal length $P=Q$, polynomial widths, and after $T$ such sweeps each surviving factor domain has affine dimension at most one over $\F_2$.
A compatible completion, or a sound rejection, is computable in time
\[
  \poly(n,r,c,v_*,h_*)\bigl(TP^2/b_0+P^2/\sqrt{b_0}\bigr).
\]
\end{proposition}

After the sweeps every factor that is not known is one of two vectors, so one bit remains to be chosen for each row and for each column.
An observed entry forbids some combinations of the bit of its row with the bit of its column, and each forbidden combination is a clause with two literals.
A formula of this kind is decided through the strongly connected components of its implication graph.
The graph can have about $P^2$ edges, which is too many to list within the time bound.
The proof finds the components by depth-first search without listing the edges.
The search needs only one operation, namely to find a neighbor of a node that has not been visited, and this operation is answered from bucket counts that are recomputed from time to time.

\begin{proof}[Proof of \cref{src:6.6}]
Step 1 (the cost of a sweep).
Each sweep learns the spans with a polynomial number of marginal calls.
The learning proceeds in rounds.
In a round, pad each annihilator basis to length $r+1$ with zero vectors.
For $t=1,\dots,r+1$, simultaneously test the extra linear residual of the $t$th vector of every row, by one call of \cref{src:6.3} with singleton rows.
Find witnesses by binary search for those rows with positive counts, using index prefixes that depend on the row.
The search determines the index of a witness bit by bit for all rows at once.
The prefix reached so far depends on the row, and the condition that the index of $b$ begins with the prefix of the row $a$ is a conjunction of separated conditions, one for each bit, so it can be appended to the residuals.
A row whose span is not yet complete has a neighbor with a vector outside $W_a$.
This vector is not orthogonal to some vector of the basis of the annihilator, so the row has a positive count in the round.
Each row therefore gains an independent vector in every nonfinal round, and this happens at most $r+1$ times because the vectors lie in $\F_2^{r+1}$.
Thus the sweep cost is polynomial times $P^2/b_0$.

Step 2 (a formula with two literals in each clause).
Write the remaining factors as $u(a)=u_0(a)+t_au_1(a)$ and $v(b)=v_0(b)+t_bv_1(b)$, with $t_a,t_b$ bits, including fixed factors by taking zero directions.
For each observed pair, forbid each pair of bit values $(i,j)$ for which the specified dot product is incorrect, that is, for which
\[
  \bigl(u_0(a)+iu_1(a)\bigr)^{T}\bigl(v_0(b)+jv_1(b)\bigr)\neq F(a,b).
\]
This is a 2-CNF in the variables $t_a$ and $t_b$, possibly with quadratically many clauses.
Its satisfying assignments correspond to the completions whose factors lie in the domains.
The clause that forbids $(i,j)$ at the pair $(a,b)$ is the implication from $t_a=i$ to $t_b=1-j$, and equally the implication from $t_b=j$ to $t_a=1-i$.
The implication predicate for each of the four patterns $(i,j)$ is itself a conjunction of the original observation predicates and one extra bilinear residual of width $O(c+r)$: the pair has to lie in $E$, and the bilinear form on the left of the display has to differ from $F(a,b)$.

Step 3 (searching the implication graph).
The nodes of the implication graph are the literals $t_a=i$ and $t_b=j$, and its edges are the implications of Step 2.
We compute its strongly connected components without enumerating its edges.
Bucket the target literals in blocks of length $b_0$.
At the start of an epoch compute the number of outgoing edges from every source into each bucket of targets that are still unvisited, by bucket counts with singleton rows, that is, by \cref{src:6.3} with the unvisited targets as the active columns.
Multiplicities in a union of predicates are harmless, since only the positivity of a count is used.
A deletion is a target that becomes visited.
Rebuild, that is, start a new epoch, after $\lceil P/\sqrt{b_0}\rceil$ new deletions.
To find an unvisited neighbor of a source, correct these counts using direct tests of the targets deleted in the current epoch, scan the buckets, and scan one positive bucket to find a neighbor.
A query costs $O(P/\sqrt{b_0}+P/b_0+b_0)$ times polynomial factors, and each rebuild costs $O(P^2/b_0)$ times polynomial factors.
Depth-first search needs only linearly many successful and final unsuccessful queries, and there are $O(\sqrt{b_0})$ rebuilds because the graph has $O(P)$ nodes.
The queries therefore cost $O(P^2/\sqrt{b_0}+Pb_0)$ in total and the rebuilds cost $O(P^2/\sqrt{b_0})$, up to polynomial factors.
The term $Pb_0$ is dominated, because $b_0^{3/2}\le P$ by the choice of $b_0$ in \cref{src:6.3}.

Step 4 (components and the assignment).
Perform the two depth-first searches for strongly connected components, the second on the transpose in decreasing finish order.
The edges of the transpose are given by the same predicates with source and target exchanged, so Step 3 applies to it as well.
This has the stated total time.
A literal in the same component as its negation rejects.
Otherwise the order of the components from sources to sinks yields a satisfying 2-CNF assignment: a variable receives the value whose literal lies in the later of the two components.
Reading off factors completes the matrix, and one final joint count checks every required entry.
No condition is imposed on entries outside the observed region.
A rejection is sound, since a completion with the fixed factors of the minor would give a satisfying assignment of the formula.
\end{proof}

\begin{remark}\label{src:6.5:rem2}
The algorithms of this section do not turn arbitrary Circuit-SAT into a problem of low width.
Their savings depend on the measured intermediate rank, on the count of feasible regions, or on the hypotheses about domains.
\end{remark}

\part{Finite characteristic}\label{part:III}
\section{Identity testing and constructive division in finite characteristic}
\label{sec:src:7}

Part~II worked over the integers.
The identity test of \cref{sec:src:5} decides whether an integer polynomial given by a small circuit is zero by computing a single number, the sum of the squares of its coefficients.
That test rests on a property of the integers: a sum of squares is zero only if every term is zero.
In this section we ask the same question modulo a prime $p$, and more generally modulo an integer $M\ge 2$, where this property is lost.

Working modulo $p$ changes the problem in two ways.
Firstly, there is no positive norm to compute, and \cref{sec:src:7.1} shows that no short fixed list of polynomial tests of low degree can take its place.
Secondly, there is more to ask for.
A polynomial with integer coefficients can be zero over $\F_p$ without being zero over $\Z$.
Its coefficients need only be multiples of $p$, and the simplest example is $(x+y)^p-x^p-y^p$.
For such a polynomial $F$ we want a sound test of the identity $F\equiv 0\pmod p$, and when the test succeeds we also want a circuit for the quotient $F/p$.
For a circuit that may represent its polynomial in an unrestricted way, building the quotient is a separate problem from deciding the identity.

The results come in two groups.
In \cref{sec:src:7.2,sec:src:7.3,sec:src:7.4} we give constructions for circuits with a specified structure.
Firstly, we treat a set-multilinear circuit whose coefficients, followed gate by gate modulo $M$, form a constraint graph with a tree decomposition of small volume.
A dynamic program over the decomposition counts the coefficients that are nonzero modulo $M$, and it produces circuits for the remainder and for the quotient of $F$ by $M$.
Secondly, we treat a sum of products of small factors in which, at every coefficient, only a bounded number of the products are nonzero modulo $M$.
In this second regime the quotient by $M$ is again built as a circuit.
Thirdly, we reduce the test for a sum of tensor networks on different trees to a small grid of coefficients; this result is a test and builds no quotient.

In \cref{sec:src:7.5,sec:src:7.6,sec:src:7.7,sec:src:7.8,sec:src:7.9} the question is a different one.
We ask when a divisibility by $M$ has a certificate in a finite free algebra over $\Z$, and how large such a certificate must be.
We find an obstruction in a lattice of integer relations between coefficients, and a way to remove it by giving the circuit more parameters.
For one family of identities, every certificate of this kind has exponential rank, while a certificate of another kind is short.

These results concern specified structural regimes and certificate languages.
They do not give a general efficient identity test over finite fields.

\subsection{The failure of positivity over a finite field}
\label{sec:src:7.1}

The integer test of \cref{sec:src:5} uses two features of $\Z$.
The integers are ordered, so a sum of squares vanishes only when each square does.
An integer of bounded size can also be recovered from its residue modulo a large enough number.
In characteristic $p$ neither feature is available.
The coefficient vector that consists of $p$ ones is not zero, yet the sum of the squares of its entries is $p$, which is zero in $\F_p$.
So this vector has nonzero support and squared norm zero.

One may hope to repair the test by replacing the sum of squares with a short list of other polynomials in the coefficients.
The next proposition rules this out for a fixed list that must work on every coefficient vector.
The degrees of the polynomials in such a list must add up to at least the number $N$ of coefficients.

\begin{proposition}\label{src:7.1}
Let $Q_1,\dots,Q_j\in\F_p[c_1,\dots,c_N]$ vanish at the zero vector.
If $\sum_i \deg Q_i<N$, then some nonzero $c\in\F_p^N$ also satisfies $Q_i(c)=0$ for all $i$.
In particular, a fixed family of quadratic scalar tests that distinguishes zero from every nonzero coefficient vector needs at least $N/2$ tests.
Coordinates of outputs in an extension field must be counted separately.
\end{proposition}

\begin{proof}
This is an elementary argument of Chevalley--Warning type.
Let $Z$ be the number of common zeros of $Q_1,\dots,Q_j$ in $\F_p^N$.
For $x\in\F_p$ the element $1-x^{p-1}$ equals $1$ when $x=0$ and equals $0$ otherwise, by Fermat's little theorem.
Hence the product $\prod_i\bigl(1-Q_i(c)^{p-1}\bigr)$ is $1$ when $c$ is a common zero and $0$ when it is not, and the number of simultaneous zeros modulo $p$ equals
\[
  \sum_{c\in\F_p^N}\ \prod_i\bigl(1-Q_i(c)^{p-1}\bigr).
\]
The product is a polynomial in $c_1,\dots,c_N$ of degree at most $(p-1)\sum_i\deg Q_i$, which is less than $N(p-1)$.
So each of its monomials $c_1^{e_1}\cdots c_N^{e_N}$ has some variable $c_k$ with exponent $e_k<p-1$.
The sum of the monomial over $\F_p^N$ is the product of the $N$ sums $\sum_{x\in\F_p}x^{e_n}$, and we claim that the factor with $n=k$ is zero.
If $e_k=0$, this factor is a sum of $p$ ones, and $p=0$ in the field.
If $0<e_k<p-1$, let $g$ generate the multiplicative group of $\F_p$.
Then $g^{e_k}\neq 1$, and since $x\mapsto gx$ permutes $\F_p$ we get $\sum_x x^{e_k}=\sum_x (gx)^{e_k}=g^{e_k}\sum_x x^{e_k}$, which forces the sum to vanish.
Every monomial therefore sums to zero, and $Z$ is divisible by $p$.
The count $Z$ includes the zero vector, so it is positive, and it cannot be one.
Hence there is a nonzero common zero.

For the second assertion, let $Q_1,\dots,Q_j$ be quadratic tests such that the zero vector is the only vector on which all of them vanish.
Their degrees add up to at most $2j$, so the first assertion gives $2j\ge N$.

For a test with values in an extension field of $\F_p$, we expand its value in a basis of the extension over $\F_p$.
Each coordinate is a polynomial test with values in $\F_p$, and it is the number and the degrees of these scalar tests that enter the argument.
\end{proof}

\begin{remark}\label{src:7.1:rem1}
\Cref{src:7.1} is about a fixed list of tests applied to arbitrary coefficient vectors.
It says nothing about an adaptive test.
It also says nothing about inputs given in a restricted representation that cannot realize every coefficient vector.
The constructions of \cref{sec:src:7.2,sec:src:7.3,sec:src:7.4} take the second way out: their inputs are circuits with a specified structure.
\end{remark}

\subsection{The coefficient state graph and its carries}
\label{sec:src:7.2}

Without a norm, we follow the coefficients themselves through the circuit, modulo $M$.
Fix one coefficient label.
At every gate the label selects one coefficient of the polynomial computed there, and the residue of this coefficient modulo $M$ is determined by the residues at the two children of the gate.
For a fixed label the residues therefore behave like a computation with $M$ possible states at each gate.
There are too many labels to run this computation once for each of them.
But a gate only sees its children, and a leaf only sees one coordinate of the label, so the dependence between labels and states is local.
We write this dependence down as a graph.
When the graph has a tree decomposition with small bags, dynamic programming over the decomposition treats all labels at once.
The same dynamic program produces the carries that are needed to divide by $M$.
They play the role of the carries in the addition and multiplication of numbers written in base $M$.

We use the typed circuits of \cref{sec:src:5.1}.
Let $F$ be an integer syntactically set-multilinear circuit.
Its variables lie in groups $X_1,\dots,X_d$, and the group $X_i$ consists of $m_i$ variables $x_{i,1},\dots,x_{i,m_i}$.
Every gate $g$ has a type $I_g\subseteq[d]$, and each monomial of the polynomial $F_g$ computed at $g$ contains one variable from each group in $I_g$ and no other variable.
A sum or difference combines two gates of the same type, and a product multiplies two gates of disjoint types.
We assume that the output has the full type $[d]$, and we write $F$ also for the output polynomial.
The modulus $M\ge 2$ is given in binary.

A coefficient label is a tuple $\alpha=(\alpha_1,\dots,\alpha_d)$ with $\alpha_i\in[m_i]$.
It names the monomial $x_\alpha=\prod_i x_{i,\alpha_i}$.
For a gate $g$, the restriction $\alpha|_{I_g}$ names the monomial $\prod_{i\in I_g}x_{i,\alpha_i}$ of type $I_g$.
We denote by $z_g(\alpha)$ the residue modulo $M$ of the coefficient of this monomial in $F_g$, and we call it the coefficient state of $g$ at $\alpha$.

Syntactic types matter because of the form they give to the recurrence for these states.
At a sum or difference $g=a\pm b$ we have $z_g(\alpha)=z_a(\alpha)\pm z_b(\alpha)$.
At a product $g=ab$ the types $I_a$ and $I_b$ are disjoint, so a monomial of type $I_g$ splits in only one way into a monomial of type $I_a$ times a monomial of type $I_b$.
Hence $z_g(\alpha)=z_a(\alpha)\,z_b(\alpha)$, an ordinary product of two residues.
There is no convolution over two overlapping groups.

\begin{definition}\label{src:7.2:def1}
The coefficient state graph of $F$ modulo $M$ is the primal graph of the following system of constraints on variables with finite domains.
There is one label variable $L_i\in[m_i]$ for each group and one state variable $Z_g\in\Z/M\Z$ for each gate.
A variable leaf $g=x_{i,j}$ imposes $Z_g=\mathbf{1}_{L_i=j}$.
A scalar leaf imposes that $Z_g$ is the residue of its integer.
A sum, difference or product gate imposes the corresponding relation between the states of its two children and its own state, that is, $Z_g=Z_a\pm Z_b$ or $Z_g=Z_aZ_b$.
The scope of a constraint is the set of variables that occur in it.
The vertices of the graph are the variables $L_i$ and $Z_g$, and two variables are joined whenever they lie in the scope of one constraint.
\end{definition}

Given values of all the label variables, the circuit determines a unique assignment of the state variables that satisfies every constraint.
It is $Z_g=z_g(\alpha)$, where $\alpha$ is the label with $\alpha_i=L_i$ for all $i$.
We refer to this fact as the unique extension of states.

Recall that a tree decomposition of a graph is a tree whose nodes carry sets of vertices, called bags.
Every vertex lies in some bag, the two ends of every edge lie together in some bag, and for each vertex the bags that contain it form a connected subtree.
The last condition is the running intersection property.
For the coefficient state graph we measure a bag $U$ by the number of ways to give values to its variables.
This number is $M$ raised to the number of state variables in $U$, times the product of the $m_i$ over the label variables in $U$.
The largest such number over all bags is the quantity $V$ in the theorem below.

We say that $F$ is a formal zero modulo $M$ when every coefficient of $F$ is divisible by $M$.
We denote the output gate by $\mathrm{out}$.
The support count of $F$ modulo $M$ is the number of labels $\alpha$ with $z_{\mathrm{out}}(\alpha)\neq 0$, and the formal identity test modulo $M$ accepts when this count is zero.
The support indicator is the polynomial $\sum x_\alpha$, summed over the same labels.
We write $\operatorname{rep}(z)$ for the representative of a residue $z$ in $[0,M-1]$, and we use the complete formal degree of a circuit as defined in \cref{src:5.1}.

The theorem says that the support count, a circuit for the remainder of $F$ modulo $M$ and a circuit for the quotient can all be obtained at a cost of $V$ times a polynomial.
What is new is the quotient.
Besides deciding that $F$ is divisible by $M$, the algorithm writes down $F/M$ as a circuit with integer constants and no division gate.

\begin{headline}
\begin{theorem}\label{src:7.2}
Given a tree decomposition of the coefficient state graph with $B$ bags, put
\[
  V=\max_{U\text{ a bag}}\ M^{\abs{U\cap\{Z_g\}}}\prod_{L_i\in U}m_i .
\]
\begin{enumerate}[label=(\roman*)]
\item There is a deterministic algorithm that computes the exact integer support count of $F$ modulo $M$.
Its bit time is $V$ times a polynomial in the input description, $d$, $B$, $\log M$ and $\log(2\max_i m_i)$.
\item In the same bound up to polynomial factors, the algorithm constructs division-free integer circuits for
\[
  R=\sum_{\alpha}\operatorname{rep}\bigl(z_{\mathrm{out}}(\alpha)\bigr)\,x_\alpha,
  \qquad
  Q=\frac{F-R}{M},
  \qquad
  x_\alpha=\prod_i x_{i,\alpha_i},
\]
where $\operatorname{rep}$ is the representative in $[0,M-1]$.
In particular it constructs the exact quotient $F/M$ whenever the formal identity test modulo $M$ accepts.
\item No factorization of $M$, no bound on the coefficient height of $F$, and no guessed quotient is required.
\item The circuits for the support indicator and for the remainder have complete formal degree bounded by a polynomial in the input size and the number of bags.
The quotient circuit has complete formal degree polynomial in these parameters and the original complete formal degree.
\end{enumerate}
\end{theorem}
\end{headline}

The proof has two parts.
Firstly, we use the usual dynamic program that counts the solutions of a system of constraints along a tree decomposition.
Run with numbers, it gives the support count.
Run with circuits in place of numbers, it gives the remainder $R$.
Secondly, we divide.
For every gate $g$ we maintain an identity $F_g=MQ_g+R_g$ in which all coefficients of $R_g$ lie in $[0,M-1]$.
When two such identities are added or multiplied, the new remainder $R_a\pm R_b$ or $R_aR_b$ is no longer reduced.
It differs from $R_g$ by $M$ times an array of small integers, the carry.
The carry at a label depends only on the states of $g$ and of its two children, so the same dynamic program computes it.

\begin{proof}
Step 1 (placing the constraints).
We assign each constraint to a bag that contains its scope.
Such a bag exists.
The scope is a clique of the graph.
For each vertex of the clique, the bags that contain it form a subtree, and any two of these subtrees meet because every edge lies in a bag.
Connected subtrees of a tree have the Helly property: if they meet pairwise, they have a common node.

Step 2 (counting).
Root the decomposition.
For a bag $U$ let $S_U$ be its intersection with the parent bag, and let $S_U$ be empty at the root.
The message of $U$ is a table $\mu_U$ with one entry for each assignment $\sigma$ of the variables in $S_U$.
For each assignment $\theta$ of the bag $U$, we multiply the indicator factors of the constraints placed at $U$ by the entries of the child messages that are compatible with $\theta$.
The entry at $\sigma$ is the sum of these products over the assignments $\theta$ that extend $\sigma$:
\begin{equation}\label{eq:S12:message}
  \mu_U(\sigma)=\sum_{\theta|_{S_U}=\sigma}\ \prod_{\kappa\text{ placed at }U}\kappa(\theta)\prod_{U'\text{ a child of }U}\mu_{U'}\bigl(\theta|_{S_{U'}}\bigr).
\end{equation}
Here $\kappa(\theta)$ is $1$ if the constraint $\kappa$ holds under $\theta$ and $0$ otherwise.
We claim that $\mu_U(\sigma)$ is the number of assignments of all variables in the bags of the subtree rooted at $U$ that extend $\sigma$ and satisfy every constraint placed in that subtree.
This follows by induction from the leaves.
By the running intersection property, a variable that occurs in the subtrees of two different children of $U$ lies in $U$.
So once $\theta$ is fixed, the subtrees of different children use disjoint sets of the remaining variables, their assignments can be chosen independently, and the counts multiply.
This is exact dynamic programming over the tree, with at most $V$ assignments per bag.

At the root the message has a single entry, the number of assignments of all variables that satisfy all constraints.
To count the support we add the unary weight $\mathbf{1}_{Z_{\mathrm{out}}\neq 0}$ as one more factor, placed at a bag that contains $Z_{\mathrm{out}}$.
By the unique extension of states, each label contributes one assignment, so no multiplicities due to state assignments remain and the root entry is the support count.
All numbers that occur count partial assignments, so they are at most $M^s\prod_i m_i$, where $s$ is the number of gates.
The integer counts therefore have at most $O(d\log(2\max_i m_i)+s\log M)$ bits.
Each bag is processed with one pass over its at most $V$ assignments, and each pass evaluates the constraints placed there and looks up one entry in each child message.
This gives the time bound in (i).

Step 3 (polynomial outputs).
For each group $i$ we attach the monomial weight $x_{i,L_i}$ to one bag that contains $L_i$.
At this bag, the term of $\theta$ in \eqref{eq:S12:message} is multiplied by the variable $x_{i,j}$ with $j=\theta(L_i)$.
We carry out the same arithmetic, with messages whose entries are gates of a circuit under construction.
Each complete assignment now contributes its monomial $x_\alpha$ once.
With $\operatorname{rep}(Z_{\mathrm{out}})$ as the output weight, the root entry is a circuit for $R$.
With the indicator $\mathbf{1}_{Z_{\mathrm{out}}\neq 0}$ as the output weight, it is a circuit for the support indicator.
These circuits are built by sharing all message entries computed before.
They do not enumerate the label assignments, and their size is $V$ times a polynomial.

We bound their complete formal degree.
An entry of $\mu_U$ is a sum of products.
Each product contains the indicator factors and label weights attached to $U$, and one entry from each child message.
A product of messages therefore uses the indicator factors and the label weights of each descendant bag at most once.
Since the complete formal degree is additive over products and is a maximum over sums, the degree of every entry is $O(s+d+B)$.
All residue predicates and their numerical output weights have bit cost polynomial in $\log M$.

Step 4 (residues and carries at every gate).
Let $g$ be a gate.
We restrict the circuit to the gates on which $g$ depends, and we keep only the label variables $L_i$ with $i\in I_g$.
Deleting the other vertices from all bags gives a tree decomposition of the coefficient state graph of this smaller circuit, with volume at most $V$.
The routine of Step 3 then produces the canonical residue array
\[
  R_g=\sum_{\alpha}\operatorname{rep}\bigl(z_g(\alpha)\bigr)\,x_\alpha ,
\]
where $\alpha$ now ranges over the labels of type $I_g$.
We call it canonical because its coefficients lie in $[0,M-1]$.

The same routine produces a signed integer carry array $C_g$ for each sum, difference or product gate $g$ with children $a$ and $b$.
In the dynamic program for $g$, the constraint at $g$ contributes the factor $1$ when it holds.
We replace this factor by the weight
\[
  \begin{cases}
    (r_a\pm r_b-r_g)/M, & g=a\pm b,\\
    (r_ar_b-r_g)/M, & g=ab,
  \end{cases}
\]
where $r_j=\operatorname{rep}(Z_j)$.
On the support of the constraint, that is, where the constraint holds, the numerator is divisible by $M$.
The divisions are then exact divisions of small explicit integers with $O(\log M)$ bits: the weight lies in $\{-1,0,1\}$ for a sum or difference and in $[0,M-2]$ for a product.
Off the support we use the weight zero.
By the unique extension of states, the root entry is the polynomial $C_g=\sum_\alpha c_g(\alpha)x_\alpha$, where $c_g(\alpha)$ is the displayed weight evaluated at the states $z_a(\alpha)$, $z_b(\alpha)$ and $z_g(\alpha)$.
The constraint at $g$ was placed in a bag that contains $Z_g$, $Z_a$ and $Z_b$.
The weights are therefore evaluated on the bag assignments that the dynamic program enumerates anyway, and no factor $M^3$ beyond the bag volume is hidden in the construction.

Step 5 (the quotient).
We maintain, for every gate $g$, the integer polynomial identity
\begin{equation}\label{eq:S12:FMQR}
  F_g=MQ_g+R_g .
\end{equation}
At a leaf we split the literal coefficient into its quotient and its canonical representative.
For a scalar leaf with integer $c$ this means $Q_g=\floor{c/M}$ and $R_g=\operatorname{rep}(c)$, and for a variable leaf it means $Q_g=0$ and $R_g=F_g$.
At the other gates we set
\begin{align*}
  Q_{a\pm b}&=Q_a\pm Q_b+C_g,\\
  Q_{ab}&=MQ_aQ_b+R_aQ_b+R_bQ_a+C_g .
\end{align*}
We check \eqref{eq:S12:FMQR} by induction.
For a sum or difference the two children have the same type, so $R_a\pm R_b$ and $R_g$ are indexed by the same labels, and the definition of the carry gives $R_a\pm R_b=R_g+MC_g$.
Hence
\[
  F_g=F_a\pm F_b=M(Q_a\pm Q_b)+R_a\pm R_b=M(Q_a\pm Q_b+C_g)+R_g .
\]
For a product the two types are disjoint.
The coefficient of $x_\alpha$ in $R_aR_b$ is then the single product $r_a(\alpha)r_b(\alpha)$, so the carry identities between scalar coefficients are polynomial identities in the original variables, and $R_aR_b=R_g+MC_g$.
Hence
\[
  F_g=(MQ_a+R_a)(MQ_b+R_b)=M\bigl(MQ_aQ_b+R_aQ_b+R_bQ_a+C_g\bigr)+R_g .
\]
At the output gate \eqref{eq:S12:FMQR} reads $F=MQ+R$ with $R$ as in (ii).
If $F$ is a formal zero modulo $M$, then $R=0$ and $Q=F/M$.

There are only polynomially many dynamic programs for residues and carries, at most two for each gate.
Each $Q_g$ is built once and is shared by all gates that use it, so shared subcircuits of the quotient are not duplicated.
This gives the bound in (ii).
The construction divides integers by $M$ only at the leaves and in the carries, and it never factors $M$, bounds the coefficients of $F$, or uses a candidate quotient, which is (iii).

Step 6 (the degree of the quotient).
Let $D_g$ be the original complete formal degree at $g$, and let $B_0$ bound the complete formal degree of all the residue and carry circuits constructed above.
We claim that $Q_g$ has complete formal degree at most $(B_0+2)D_g-1$.
At a leaf $D_g=1$ and $Q_g$ is a constant, of degree $1\le B_0+1$.
At a sum or difference the degree of $Q_g$ is the largest of the degrees of $Q_a$, $Q_b$ and $C_g$, hence at most $(B_0+2)\max(D_a,D_b)-1$.
At a product $D_g=D_a+D_b$, and the four terms of $Q_{ab}$ have degrees at most
\[
  1+(B_0+2)D_a-1+(B_0+2)D_b-1,\qquad B_0+(B_0+2)D_b-1,\qquad B_0+(B_0+2)D_a-1,\qquad B_0 ,
\]
each of which is at most $(B_0+2)(D_a+D_b)-1$.
So the bound propagates through the recurrence.
By Step 3 we may take $B_0=O(s+d+B)$, and this proves (iv).
\end{proof}

\begin{remark}\label{src:7.2:rem1}
The parameter $V$ is the volume of the domains in a tree decomposition of the whole coefficient state graph, and the decomposition is supplied and verified.
It should not be confused with the width of a tensor tree chosen for the final output.
Different internal partitions of the groups and shared subcircuits are allowed.
Contraction along a graph decomposition is classical; see Markov and Shi \cite{MS08}.
The additional operation here is the construction of an integral quotient in the original polynomial coordinates.
\end{remark}

\begin{remark}\label{src:7.2:rem2}
The method extends to a fixed extension field $\F_{p^a}$.
For the support test one uses elements of the field as states.
For the quotient one works in the finite free lift $\Z[t]/(\widetilde{g}(t))$, where $g$ defines the field and $\widetilde{g}$ is its monic integral lift.
Canonical coordinates modulo $p$ and their exact carries give the quotient in that lift.
The size of the state domain and the multiplication constants of the lift are charged to the cost.
\end{remark}

\subsection{Division for sums with bounded modular overlap}
\label{sec:src:7.3}

The graph method is not the only way to build the quotient.
The second construction applies to a polynomial given as a sum $F=\sum_i P_i$ of products of local coefficient arrays.
A product may have many factors, and it may overlap extensively with the other products, since different products may split the groups in different ways.
Yet it can happen that at each coefficient only a few of the products have a nonzero residue modulo $M$.
This property is enough.

The construction runs as follows.
Each product is reduced modulo $M$ on its own, which is possible because its factors are small.
The sum $W$ of the reduced products has coefficients in a bounded range $[0,H]$, and it remains to subtract from every coefficient $W[u]$ the multiple $M\floor{W[u]/M}$.
On a bounded range the function $j\mapsto\floor{j/M}$ agrees with a polynomial.
So we need a way to apply a polynomial to every coefficient of a circuit, and to obtain the result as a circuit again.
We call such an operation a coefficientwise transform.
The moments of \cref{sec:src:5} are numbers, obtained by summing a transformed array that is never written down.
Here the transformed array itself is needed, and the transform must output a circuit.
The following theorem provides it.
When the degree of the polynomial is fixed, the cost is below the number $t^d$ of coefficients by a fixed power.

We fix the notation.
The circuits have $d$ groups, each with $t\ge 2$ variables, so a coefficient index is a tuple $u\in[t]^d$ and $x_u=\prod_i x_{i,u_i}$ is its monomial.
For a circuit $F$ of full type, $F[u]$ denotes the coefficient of $x_u$.
A polynomial $\Phi\in\Q[z_1,\dots,z_a]$ is called integer-valued on $\Z^a$ when it takes integer values at all integer points.
An example is $\binom{z}{2}=z(z-1)/2$.
We assume that $\Phi$ is given explicitly by its rational coefficients, and $\operatorname{enc}(\Phi)$ is the length of this encoding.

\begin{theorem}\label{src:7.3}
Let $F_1,\dots,F_a$ be syntactically set-multilinear integer circuits of full type on $d$ groups of alphabet size $t\ge 2$, of total encoding length $S$.
Let $\Phi\in\Q[z_1,\dots,z_a]$ be explicitly given, integer-valued on $\Z^a$, and of total degree at most $R\ge 2$.
Set $x_R=(2/3)^R$ and $\eta_R=x_R/32$.
For
\[
  d\ge C_0R(9/4)^R
\]
with an absolute sufficiently large constant $C_0$, the integer circuit of full type
\[
  \sum_{u\in[t]^d}\Phi\bigl(F_1[u],\dots,F_a[u]\bigr)\,x_u
\]
can be constructed in bit time and binary encoding length bounded by $T$ with
\begin{equation}\label{eq:src:7.1}
\begin{split}
  \log_2 T\le{}&(1-\eta_R)\,d\log_2 t\\
  &+CR^3(9/4)^R\Bigl(\log_2\bigl(S+d+R+\operatorname{enc}(\Phi)+\log(2t)+2\bigr)+R+1\Bigr),
\end{split}
\end{equation}
where $C$ is an absolute constant.
All circuit operations are division-free, and the scalar straight-line programs need not have small expanded integer values.
For fixed $R$ this is a fixed positive saving in the exponent of the number of coefficient indices, up to an overhead that is polynomial in the description.
\end{theorem}

The proof combines three ingredients.
Firstly, the carry recurrence of \cref{src:7.2} is applied to circuits without variables.
It divides an integer given by a circuit by an explicit modulus without evaluating the integer, and it lets us form binomial coefficients $\binom{a}{j}$ of such integers.
Secondly, a contraction that outputs a circuit is constructed.
Given at most $R$ products of small factors, it builds a set-multilinear circuit for their coefficientwise product.
It colors the coefficient positions with three colors so that every factor avoids one color.
The coefficientwise product then becomes the trace of a product of three matrices, which fast matrix multiplication computes with a saving.
Thirdly, a general $\Phi$ is reduced to such coefficientwise products.
Monomial interpolation over $\Q$ is not an operation of integer circuits, so we expand $\Phi$ in binomial coefficients, which keeps every step integral.

\begin{proof}
Step 1 (scalar carries).
A scalar integer DAG is a circuit without variables.
It computes a single integer $a$, which may have exponentially many bits.
Let $m$ be an explicit positive modulus.
At every gate $g$ of the DAG, with value $a_g$, we maintain
\[
  a_g=mq_g+r_g,\qquad 0\le r_g<m .
\]
The residues $r_g$ are computed numerically modulo $m$.
The quotients $q_g$ are not evaluated, and they remain the gates of a scalar DAG.
At sums and products the carries are $(r_u\pm r_v-r_g)/m$ and $(r_ur_v-r_g)/m$ respectively, which are divisions of explicit bounded integers.
The recurrences for the quotients are the scalar versions of those in \cref{src:7.2}:
\[
  q_{u\pm v}=q_u\pm q_v+\frac{r_u\pm r_v-r_g}{m},\qquad
  q_{uv}=mq_uq_v+r_uq_v+r_vq_u+\frac{r_ur_v-r_g}{m}.
\]
Thus the quotient DAG has encoding length polynomial in the original length and $\log(2m)$, whatever the magnitude of $a$.
In particular, for an integer $a$ given by a scalar DAG one can construct a scalar DAG for the value $\binom{a}{j}$.
One forms the falling factorial $a(a-1)\cdots(a-j+1)$, which is divisible by $j!$, and takes the quotient DAG for the modulus $m=j!$.

Step 2 (local decomposition).
We apply \cref{src:5.6} to the given circuits with
\[
  h=\floor{x_R^2\,d/(2^{20}R)} .
\]
We increase $C_0$ so that this is positive; any $C_0\ge 2^{20}$ will do.
Each circuit becomes a sum of terms, and each term is a product of factors whose types partition $[d]$ into sets of at most $h$ groups.
We call such a term a partition product, and we call the type of a factor its scope.
Since a term has at most $3d/h$ factors, the number of factors per term is $K=O(R(9/4)^R)$.
The split depth is $O(R+\log(R+2))$, and the number of terms per circuit is $(S+d)^{O(K)}$.
For a factor $f$ with scope $B$ and a local label $u_B\in[t]^B$, the local coefficient entry $f[u_B]$ is obtained by substituting $1$ for the variables $x_{i,u_i}$ with $i\in B$ and $0$ for all other variables of $f$.
This gives the entry as a scalar DAG, without evaluating a potentially huge integer.

Step 3 (coloring the slots).
Consider a Hadamard product of $r\le R$ chosen partition products $P_1,\dots,P_r$, each with scopes of size at most $h$.
By this we mean the polynomial
\begin{equation}\label{eq:S12:hadamard}
  \sum_{u\in[t]^d}\ \prod_{\ell=1}^{r}P_\ell[u]\ x_u ,
\end{equation}
whose coefficients are the coefficientwise products.
We want a set-multilinear circuit for it.
For $r=1$ the polynomial is $P_1$ itself, and we directly emit the product of its local factor polynomials $\sum_{u_B}f[u_B]\,x_{u_B}$.

Let $r\ge 2$.
We call the $d$ positions of a coefficient index its slots.
A slot is incident to a factor when it lies in the scope of the factor, so every slot is incident to $r$ factors, one from each product.
Assign to each factor, at random and independently, a forbidden color in $\{1,2,3\}$.
Give each slot a uniformly chosen color that is not forbidden by any incident factor, if one exists, using an independent tie breaker.
If all three colors are forbidden, put the slot in a fourth, bad group.
This yields three good groups $C_1,C_2,C_3$ and the bad group $C_0$.
A slot is bad when the forbidden colors of its $r$ factors cover all three colors.
By inclusion and exclusion its probability of being good is thus
\[
  \gamma_r=3(2/3)^r-3(1/3)^r ,
\]
and its probability of having a specified good color is $\gamma_r/3$.

The indicators of two slots that share no factor are independent, and each slot shares a factor with at most $r(h-1)$ others.
For each of the four groups, the variance of its size is therefore at most $d(1+r(h-1))/4$, because every variance and covariance of two indicators is at most $1/4$ in absolute value.
The expected sum of the four squared deviations is at most $d(1+rh)$.
Hence there exists a choice of colors and tie breakers for which all four sizes $\abs{C_j}$ are within $2\sqrt{d(1+rh)}$ of their expectations.
We find such a choice deterministically by the method of conditional expectations.
The conditional expectation of the sum of squared deviations is a sum of terms, one for each pair of indicators.
Weighting any pair of indicators requires examining at most $2r$ incident choices.
The cost is polynomial in the description times $3^{O(R)}$.

Step 4 (the trace).
Fix an assignment of labels to the slots of the bad group.
Every factor misses at least one of the three good groups, namely the one with its forbidden color.
We assign the factor to a matrix on the other two groups.
A factor whose scope meets fewer than two good groups causes no problem, and neither do several factors with the same scope.
Let the three matrices be $A_{12}$, $A_{23}$ and $A_{31}$.
The rows of $A_{jk}$ are indexed by the labelings of $C_j$ and its columns by the labelings of $C_k$.
The entry of $A_{jk}$ at a pair of labelings is the product of the local coefficient entries of the factors assigned to $A_{jk}$, read at these labelings and at the fixed bad labels.

For each good slot $i$, we assign ownership of its output variable to just one matrix that contains the slot among its indices.
We multiply the variable $x_{i,u_i}$ into the corresponding entries of its owner, namely the entries whose index gives the label $u_i$ to the slot $i$.
Thus the three matrices have disjoint owned types.
Their trace product
\[
  \tr(A_{12}A_{23}A_{31})
\]
is a syntactically set-multilinear circuit over the integer polynomial ring.
It gives the desired sum of coefficient monomials on the good groups.
We multiply it by the monomial of the fixed bad assignment and sum the resulting circuits over all bad assignments.
Equality with \eqref{eq:S12:hadamard} follows by expanding the trace.
The common matrix indices are the common coefficient labels, each factor entry appears once, and each variable is inserted once.

Step 5 (the size of the contraction).
Strassen's algorithm with seven products \cite{Str69} is valid over this polynomial ring.
It only adds entries of one matrix, which have the same owned type, and multiplies entries of different matrices, which have disjoint owned types.
So it stays within set-multilinear circuits.
We pad the three matrices to a common side.
Counting gates as a power of $t$, the exponent is
\[
  \abs{C_0}+\log_2(7)\max_{1\le j\le 3}\abs{C_j}
  \le\Bigl(1-\bigl(1-\log_2(7)/3\bigr)\gamma_r\Bigr)d+2\bigl(1+\log_2(7)\bigr)\sqrt{d(1+rh)} .
\]
The first term counts the bad assignments and the second term the cost of one matrix product.
The inequality uses $\abs{C_0}\le(1-\gamma_r)d+2\sqrt{d(1+rh)}$ and $\abs{C_j}\le\gamma_rd/3+2\sqrt{d(1+rh)}$.

Our choice of $h$ and the threshold for $d$ make the right side at most $(1-\eta_R)d$.
Indeed, for $2\le r\le R$ we have $\gamma_r=3(2/3)^r(1-2^{-r})\ge(9/4)x_R$, and $1-\log_2(7)/3>0.06$.
So the first term is at most $(1-0.135\,x_R)d$.
For the second term, $rh\le Rh\le x_R^2d/2^{20}$ and $1\le x_R^2d/2^{20}$, so $d(1+rh)\le 2^{-19}x_R^2d^2$ and the second term is at most $8\cdot 2^{-19/2}x_Rd<0.012\,x_Rd$.
The sum is at most $(1-0.123\,x_R)d\le(1-x_R/32)d$.
The local tables, including the ownership variables, take no more than the padded matrix cost and the cost $t^h$ of the local entries.
This establishes the claimed size of the contraction as a symbolic circuit.

Step 6 (integer-valued transforms).
Expand $\Phi$ in the multivariate Newton basis
\[
  \Phi(z)=\sum_{\abs{j}\le R}c_j\prod_i\binom{z_i}{j_i},\qquad c_j\in\Z .
\]
The coefficients $c_j$ are finite differences of $\Phi$ on a grid of consecutive integers, hence integers.
For an input that is a sum $z=\sum_\ell z_\ell$ we use the Vandermonde identity, coefficient by coefficient,
\[
  \binom{z}{j}=\sum_{\sum_\ell j_\ell=j}\ \prod_\ell\binom{z_\ell}{j_\ell} .
\]
It is valid for signed integer values, by the formal binomial expansion of $(1+X)^{z}=\prod_\ell(1+X)^{z_\ell}$.
We apply it to each $F_i[u]$, written as the sum of the coefficients of its partition products.
Since $\abs{j}\le R$, at most $R$ of the selected partition products have positive indices, and the others contribute the factor $\binom{z_\ell}{0}=1$.

Within one such product term the coefficient is $z_\ell=\prod_B a_B$, where $a_B$ runs over the local scalar entries of its factors.
We expand $\binom{\prod_B a_B}{j_\ell}$ in the separate binomial bases $\binom{a_B}{e_B}$ of the entries $a_B$.
As a polynomial in the $a_B$, its degree in each coordinate is at most $j_\ell$, and its finite differences are integers, since it is integer-valued.
The at most $(R+1)^K$ basis terms can be constructed by evaluation on a finite grid, at integer height polynomial in $R$ and $K$.
In each basis term we replace every local entry $a_B$ by the scalar binomial DAG for $\binom{a_B}{e_B}$ constructed in Step 1.
The factor scopes do not change, so each basis term is again a partition product with scopes of size at most $h$.

Altogether, every coefficient $\Phi(F_1[u],\dots,F_a[u])$ is an integer combination, with weights independent of $u$, of products of the coefficients of at most $R$ such partition products.
We apply the contraction of Steps 3 to 5 to every resulting tuple and add the circuits with their explicit integer weights.
The tuple with no selected product contributes a multiple of $\prod_i\sum_j x_{i,j}$.

Step 7 (accounting).
It remains to charge all operations outside the label exponent.
The distribution of the terms and the lists of selected factors cost $(S+d+R+\operatorname{enc}\Phi)^{O(RK)}$.
The lists of binomial decorations and the finite differences contribute at most $(R+1)^{O(RK)}$, and a bit overhead in the coefficients that is polynomial in $K$, $R$ and the explicit encoding of $\Phi$.
Coloring and the construction of the factors cost $3^{O(R)}$ times a polynomial overhead in the same sizes.
The split depth of the original DAG and the binary addresses add logarithmic factors.
Since $RK=O(R^2(9/4)^R)$, all of these terms are absorbed in the second term of \eqref{eq:src:7.1} with an absolute constant $C$.
The construction never requires the expanded integer heights of the original scalar DAGs.
This proves the stated uniform estimate, which is a conservative one.
\end{proof}

We return to sums of products.
Let $F=\sum_i P_i$ be a supplied list of integer partition products.
Each term $P_i$ is a product of factors with disjoint scopes that partition the full set of groups, and the partition may change from term to term.
The factors are given by circuits, so their coefficients are scalar DAGs and may be huge integers.

\begin{definition}\label{src:7.3:def1}
The modular overlap of the list $F=\sum_i P_i$ is the maximum, over coefficient indices $u$, of the number of terms with $P_i[u]\not\equiv 0\pmod M$.
We also call it the residue overlap.
\end{definition}

This is not a bound on the number or on the magnitudes of the nonzero integer summands.
At one index many terms may be nonzero integers, provided that all but a few of them are multiples of $M$.

The corollary below builds the quotient and the remainder of $F$ by $M$ when the modular overlap is bounded.
In its statement, an ordinary circuit is a circuit in the sense of \cref{sec:src:5.1}.
We write $N=d\log_2 t$, so that $2^N=t^d$ is the number of coefficients.
We call a construction subdense when its cost is $2^{N-s}$ with a saving $s$ that tends to infinity with $N$.
The letters $K$ and $h$ now have new meanings: $K$ is the bound on the overlap, and $h$ bounds the sizes of the scopes in the supplied list.
The degree of the transform to which \cref{src:7.3} is applied is called the order and is denoted $R_0$, because $R$ now denotes the remainder.

\begin{corollary}\label{src:7.4}
For a given modulus $M\ge 2$ and a modular overlap bound $K$, one can construct ordinary division-free integer circuits $Q$ and $R$ with
\[
  F=MQ+R,\qquad 0\le R[u]<M\ \text{ for every coefficient }u .
\]
\begin{enumerate}[label=(\roman*)]
\item The initial work is polynomial in the list encoding, $M$, $d$, $t^h$ and $\log(2t)$, where $h$ bounds the local scope sizes of the list.
No bound on expanded heights is required.
\item The remaining construction has the bound of \cref{src:7.3}, with order $R_0=\max(2,(M-1)K)$ on the resulting typed DAGs, subject to its threshold.
\item The overlap promise is checkable by exact nonnegative moments.
\item For fixed $M$ and $K$ the resulting transform has a fixed positive saving in the exponent of the number of coefficient indices.
\item Let $N=d\log_2 t$, let the description logarithms be at most $N^\beta$, and let $R_0\le\kappa\log_2 N$, where
\[
  \beta+3\kappa\log_2(3/2)<1 .
\]
Then the construction is subdense, provided the size threshold and the charged bound on the initial work hold.
In particular this includes overlap that grows logarithmically and sufficiently slowly at a fixed modulus.
\end{enumerate}
\end{corollary}

\begin{proof}
Step 1 (reducing each term).
At every local scope we enumerate its coefficient entries, at most $t^h$ of them.
We split each entry, which is a scalar DAG, into a quotient and a canonical residue by the scalar carries of Step 1 in the proof of \cref{src:7.3}, with modulus $M$.
The residues are explicit numbers in $[0,M-1]$.
For a factor with scope $B$ they give local typed indicator polynomials $E_a$, one for each residue $a$: the polynomial $E_a$ is the sum of the monomials $x_{u_B}$ over the local labels $u_B$ at which the entry has residue $a$.
The quotients give a local quotient polynomial whose coefficients are scalar DAGs.

We combine the disjoint scopes within a product one factor at a time, using cumulative residue states.
Suppose that the partial product of the factors treated so far has indicator polynomials $D_a$, where $D_a$ marks the labels at which the partial product has residue $a$.
After multiplication by the next factor, with indicators $E_b$, the indicators become
\[
  D'_c=\sum_{ab\equiv c\ (\mathrm{mod}\ M)}D_aE_b .
\]
The quotient of the partial product is updated as in the product rule of \cref{src:7.2}, with the local carry polynomial
\[
  \sum_{a,b}\floor{ab/M}\,D_aE_b .
\]
This is correct because $\sum_a aD_a\cdot\sum_b bE_b=\sum_{a,b}ab\,D_aE_b$ and $ab=M\floor{ab/M}+\operatorname{rep}(ab)$.
All sums and products here are ordinary typed polynomial operations, since $D_a$ and $E_b$ have disjoint types.
Thus each term becomes
\[
  P_i=MQ_i+W_i
\]
with $W_i=\sum_c c\,D_c$ canonical, that is, with coefficients in $[0,M-1]$.
We also obtain its indicator of nonzero residues $L_i=\sum_{c\neq 0}D_c$.
The work so far is the initial work of (i).
It enumerates local tables and pairs of residues, and it never expands a scalar DAG.

Set $Q_0=\sum_i Q_i$ and $W=\sum_i W_i$.
Then $F=MQ_0+W$.
At each index $u$ at most $K$ of the $W_i[u]$ are nonzero, and each is at most $M-1$, so
\[
  0\le W[u]\le(M-1)K=H .
\]

Step 2 (the carry of the sum).
Let $J_H$ be the polynomial of degree at most $H$ that interpolates the values $J_H(j)=\floor{j/M}$ at the consecutive integers $0,\dots,H$.
Its Newton coefficients are finite differences of integers, hence integers.
So $J_H$ is integer-valued on all integers, and its rational encoding has cost polynomial in $H+\log M$.
We apply \cref{src:7.3}, with the single circuit $W$ and $\Phi=J_H$, to obtain a circuit for the coefficient polynomial
\[
  C=J_H^{\circ}(W)=\sum_u J_H\bigl(W[u]\bigr)\,x_u .
\]
The theorem requires a degree bound of at least $2$, which is why the order is $R_0=\max(2,H)$.
This is (ii).
Now set
\[
  Q=Q_0+C,\qquad R=W-MC .
\]
The identity $F=MQ+R$ and the canonical range follow coefficient by coefficient, because $C[u]=\floor{W[u]/M}$ for $0\le W[u]\le H$.
Statement (iv) is the statement of \cref{src:7.3} for fixed order.

Step 3 (identity testing).
To decide whether $F$ is a formal zero modulo $M$, we evaluate $R$ at the point where all variables equal one.
Since $R$ is a nonnegative coefficient array, this value is zero only if $R=0$.
The value is at most $(M-1)t^d$.
The exact integer can therefore be recovered by evaluating the circuit modulo a number with $O(d\log(2t)+\log M)$ bits, even if some intermediate integer coefficients are huge.

Step 4 (checking the promise).
Let $L=\sum_i L_i$, so that $L[u]$ is the number of terms with a nonzero residue at $u$.
The quantity
\[
  \sum_u\binom{L[u]}{K+1}
\]
is nonnegative, and it vanishes when and only when the promised cap $L[u]\le K$ holds at every $u$.
It can be computed by the corresponding integer-valued transform, or by its scalar moment version, followed by evaluation at ones.
Its order $K+1$ and safe bounds on the bits of the count are charged.
This is (iii).
In the statement for growing order, we enlarge the charged order to cover this check if needed.

Step 5 (growing order).
Assume the hypotheses of (v).
Since $(9/4)^{R_0}=2^{2R_0\log_2(3/2)}\le N^{2\kappa\log_2(3/2)}$, the logarithm of the overhead in \eqref{eq:src:7.1} is $N^{\beta+2\kappa\log_2(3/2)+o(1)}$.
Since $(2/3)^{R_0}\ge N^{-\kappa\log_2(3/2)}$, the saving $\eta_{R_0}N$ is at least $N^{1-\kappa\log_2(3/2)}/32$.
The displayed strict inequality says that the exponent of the saving exceeds the exponent of the overhead.
So the cost of the transform is $2^{N-s}$ with $s\ge N^{1-\kappa\log_2(3/2)}\,(1/32-o(1))$.
This gives the claim.
The claim concerns lists that satisfy these hypotheses.
It is not a promise on arbitrary input lists.
\end{proof}

\begin{remark}\label{src:7.3:rem1}
In \cref{src:7.4} the modulus $M$ is fixed when one infers the saving for logarithmically growing overlap.
The algorithm is also valid over a fixed extension field.
One lifts the multiplication of the field to a finite free algebra over $\Z$ and applies the bounded interpolation separately to each canonical coefficient coordinate.
Integer summands that are large but divisible by $M$ do not increase the overlap.
The quotient is compiled into a circuit by the construction itself.
There is no assumption of a polynomial multiplier whose division by $M$ would be carried out afterwards by a procedure without proof.
\end{remark}

\subsection{Reconstruction by relations between different trees}
\label{sec:src:7.4}

The two constructions above use structure that is shared by the whole input: one tree decomposition for the whole circuit, or a bound on the overlap of all terms.
In this subsection the input is a sum $F=\sum_i T_i$ in which every term has a good structure of its own, and the structures of different terms are unrelated.
Each $T_i$ is a tensor network laid out on a tree, so it has low rank across every edge of its own tree.
The trees differ, and the sum need not have low rank across any cut.

The idea is to use the identity $F=0$ that we want to test.
If it holds, then $T_i=-\sum_{j\neq i}T_j$, so the values of $T_i$ on a small set of slots can also be described through the other terms, and these have low rank across the cuts of their own trees.
We check relations of this kind on a few small slices of $F$.
If a check fails, we have found a nonzero coefficient of $F$.
If all checks pass, then every term, restricted to the chosen set of slots, is determined by its values at a few sample labels.
Doing this for several disjoint sets of slots reduces the test of $F=0$ to a grid of coefficients.

We fix the setting.
The coefficient ring, denoted $R$ in this subsection, is a field or the ring $\Z/M\Z$ with $M$ given in binary.
A tensor tree network on $d$ physical slots consists of a binary tree, an index on each edge, and a local tensor at each vertex.
The edges are called bonds, and each bond index takes at most $w$ values; $w$ is the bond width.
Every physical slot $a$ is attached to a vertex and has an alphabet of size $v_a$.
We write $t$ for a bound on these alphabet sizes.
The local tensor at a vertex has one index for each incident bond and one for the slot at that vertex, if there is one.
The network defines an array $T$ indexed by the assignments of labels to the slots.
Its entry at an assignment is obtained by fixing the physical indices, multiplying the local tensors, and summing over all values of the bond indices.
The sizes of the local tensors are charged to the input.

Let $T_i$ be tensor tree networks on the same physical coefficient slots.
Each uses an arbitrary binary tree, which we call its layout, local tensors of charged size, and bond width at most $w$.
Put $F=\sum_i T_i$.

A connected piece of a tree is a set of vertices that induces a connected subtree.
Its external bonds are the edges that join it to the rest of the tree.
Consider a connected piece that contains at most $h$ physical slots and has at most $b$ external bonds, where $b$ is fixed.
It has at most $b$ outside components, and each of them attaches to the piece through just one bond, because a tree has no cycle.
When we compare pieces of different trees, we identify a piece with the set of slots at its vertices.

Let $P$ be a set of slots.
For an assignment $o$ of labels to the slots outside $P$, the array $u_P\mapsto T[u_P,o]$ is called a fiber of $T$ on $P$, and we say that it is attained by the outside assignment $o$.
A linear combination of fibers need not be attained by any assignment.
The algorithm must evaluate the full sum $F$ at explicit assignments, so it always keeps fibers together with assignments that attain them.

Suppose that $P$ is a connected piece of the tree of $T$.
The fiber at $o$ is obtained by contracting the local tensors of the piece with one vector for each outside component.
The vector of a component is the contraction of that component at the labels that $o$ gives to its slots, and it has one coordinate for each value of the attaching bond.
We call it the message of the component at $o$.
The fiber is thus a multilinear function of at most $b$ messages with at most $w$ coordinates each.
This is the structural reason why we can learn the outside fibers of a piece without enumerating all the assignments of the other physical slots.

A query cell is a set $C$ of physical slots such that each layout $i$ has a connected piece $P_i(C)$ that contains $C$ and satisfies the two bounds above.
The pieces of different layouts may overlap in any way, and the useful query cells for different layouts need not come from a single common refinement.
We write $N_C=\prod_{a\in C}v_a$ for the full alphabet size of the cell.
A reconstruction on $C$ consists of a set of labelings of $C$, called sample labels, and a matrix $D_C$ over $R$ that recovers every fiber on $C$ of every $T_i$ from its values at the sample labels.

The theorem bounds the number of sample labels that are needed, and it turns disjoint query cells into a smaller grid on which $F$ has to be tested.

\begin{theorem}\label{src:7.5}
Over a field, or over $R=\Z/M\Z$ with binary modulus, let $L=1$ in the field case and $L=1+\ceil{\log_2 M}$ in the modular case.
\begin{enumerate}[label=(\roman*)]
\item Each connected piece $P$ as above has a selected list of at most $(wL)^b$ coefficient fibers, each attained by an explicit outside assignment, which span all its fibers as an $R$-module.
\item After checking the local slices of the full sum that are indicated in the proof, one can construct a reconstruction on each query cell $C$ with at most
\[
  \rho_C\le\min\Bigl(N_C,\ L\sum_{i\neq j}a_{i,P_i(C)}\,a_{j,P_j(C)}\,t^{\abs{(P_i(C)\cap P_j(C))\setminus C}}\Bigr)
\]
sample labels.
Here $a_{i,P}$ is the size of the selected fiber list of the piece $P$ in the layout $i$, and $N_C$ is the full alphabet size of the cell.
\item For any disjoint chosen cells $\mathcal{C}$, identity testing of the sum $F$ is reduced to the final grid of size
\[
  G(\mathcal{C})=\prod_{C\in\mathcal{C}}\rho_C\prod_{a\notin\cup\mathcal{C}}v_a ,
\]
where $v_a$ is the alphabet size of the slot $a$.
\item The setup is polynomial in the charged explicit source, $d$, $w$, $L$, $t^h$, $(wL)^b$ and the number of query cells, plus the cost of evaluating $F$ on the final grid.
A failure of any test gives a nonzero coefficient of $F$.
\end{enumerate}
\end{theorem}

The proof first learns, for each outside component of each piece, a short list of assignments whose messages span all messages of that component.
This is done by one pass over the component and never enumerates its assignments.
Products of these lists give the selected fibers of the pieces.
The relation checks evaluate $F$ on the pieces at the selected outside assignments.
When they pass, the selected fibers of $T_i$ are expressed through the other terms $T_j$, and the cut structure of the layout $j$ then compresses them further.
This yields a short list of explicit arrays on the cell that span all fibers on the cell, and sample labels are chosen as generating rows of the matrix formed by these arrays.

\begin{proof}
Step 1 (samples for one outside component).
We work in one outside component of a piece, rooted at the vertex where it attaches.
For a vertex $x$ of the component, a message at $x$ is the vector, indexed by the bond from $x$ towards the root, obtained by contracting the part of the component below $x$ at an assignment of its slots.
At a leaf we enumerate its label vectors, one for each label of its slot.
At each internal vertex we make candidates by contracting the local tensor with all pairs of selected sample messages of its children and with each value of its local label, when a slot is present.
A message at $x$ is a multilinear function of the messages of the children.
Hence the module generated by the candidates contains all possible messages at $x$.
Over a field we retain a maximal independent set of candidate columns.
Over $\Z/M\Z$ we go through the candidates and greedily include a column that lies outside the module generated by the columns included so far.
Membership is tested by the Hermite normal form of the integer lattice generated by the columns with $M$ times the identity adjoined.
Each such addition at least doubles the size of the finite submodule, which has at most $M^w$ elements, so at most $w\log_2 M$ additions are possible.
In both cases at most $wL$ columns are kept.
With each column we store an assignment that attains it.
An arbitrary linear combination of attained columns would not serve, because the full sum is evaluated at these assignments later.
This gives a polynomial induction throughout the tree.

Step 2 (selected fibers of a piece).
Let $P$ be a connected piece.
We take the product of the sample lists at its at most $b$ external bonds.
This is a list of at most $(wL)^b$ outside assignments, and we evaluate the fibers of the piece at these assignments.
By multilinearity they generate all fibers of $P$.
We discard redundant fibers, by elimination over a field or by the greedy rule of Step 1, and we keep for each chosen fiber the outside assignment that attains it.
This proves (i).

Step 3 (the relation checks).
Let $C$ be a query cell.
For every layout $i$ and every selected outside assignment $o$ of the chosen piece $P_i(C)$, we evaluate the full sum $F$ at $o$ on all labels of $P_i(C)$.
These are the local slices of (ii), and each has at most $t^h$ entries.
If any coefficient is nonzero, we reject, and that coefficient is a nonzero coefficient of $F$.
If all tests pass, the selected fibers of $T_i$ are the negative sums of the corresponding restrictions of all other terms:
\begin{equation}\label{eq:S12:relation}
  T_i[u,o]=-\sum_{j\neq i}T_j[u,o]\qquad\text{for all labelings }u\text{ of }P_i(C).
\end{equation}

Step 4 (generators for the fibers on the cell).
Fix $i$, a selected outside assignment $o$ of $P_i(C)$, and another layout $j\neq i$.
Set $Q=P_j(C)$.
We look at the fibers on $C$ of the term $T_j$ that occur on the right of \eqref{eq:S12:relation}, that is, at outside assignments that agree with $o$ outside $P_i(C)$.
Each of them is the restriction of a fiber of $T_j$ on $Q$ to fixed labels on $Q\setminus C$.
The fiber on $Q$ is a combination, with coefficients in $R$, of the selected fibers of $T_j$ on $Q$, and restricting this expression to the labels on $Q\setminus C$ gives an expression for the fiber on $C$.
The labels on $Q\setminus P_i(C)$ are fixed by $o$, and the labels on $(Q\cap P_i(C))\setminus C$ range over all values.
The possible fibers on $C$ are therefore generated by the following local arrays: the restrictions to $C$ of the selected fibers of $T_j$ on $Q$, with the labels in $Q\setminus P_i(C)$ fixed as in $o$ and the labels in $(Q\cap P_i(C))\setminus C$ enumerated.
For the pair $(i,j)$ there are at most
\[
  a_{i,P_i(C)}\;a_{j,P_j(C)}\;t^{\abs{(P_i(C)\cap P_j(C))\setminus C}}
\]
such arrays, each of length $N_C$.

These local arrays span all fibers of $T_i$ on $C$.
Indeed, a fiber of $T_i$ on $C$ is the restriction of a fiber of $T_i$ on $P_i(C)$.
By Step 2 the latter is a combination of the selected fibers of $T_i$ on $P_i(C)$, and by \eqref{eq:S12:relation} each selected fiber is a negative sum of restrictions of the other terms, which we have just expressed through the local arrays.
The lengths and the number of the local arrays are bounded by the displayed resources, because the total intersection scope $(P_i(C)\cap P_j(C))\setminus C$ has at most $h$ slots.

Step 5 (sample labels).
We form the explicit matrix whose columns are the local arrays of Step 4 for all ordered pairs $i\neq j$.
Its rows are indexed by the $N_C$ labelings of $C$.
We choose rows that generate the module of all rows, by elimination over a field or by the finite submodule argument of Step 1.
In the field case their number is at most the number of columns, and in the modular case at most $L$ times this number.
It is also at most $N_C$.
This is the bound on $\rho_C$.
The indices of the chosen rows are the sample labels.
Every row is a combination of the chosen rows, and the coefficients of these combinations form a matrix $D_C$ with rows indexed by the labelings $u$ of $C$ and columns by the sample labels $s$.
Every vector $f$ in the module generated by the columns then satisfies $f[u]=\sum_s D_C[u,s]\,f[s]$.
So restricting to the samples and then applying $D_C$ fixes every fiber on $C$ of every $T_i$.
This proves (ii).

Step 6 (the final grid).
Let $\mathcal{C}$ be a family of disjoint cells.
The reconstruction map of a cell $C$ sends an array to the array obtained by restricting its $C$ coordinates to the samples and applying $D_C$.
It fixes every $T_i$ by Step 5, and it is linear, so it preserves the sum $F$.
The maps of disjoint cells act on different coordinates and commute.
Hence $F$ is the image, under the composition of these maps, of its restriction to the product of the sample sets of the cells with the full alphabets of all uncompressed coordinates.
This product is the final grid, of size $G(\mathcal{C})$.
If the sample module of some cell is zero, the reconstructed sum is zero.
Otherwise we test $F$ on the final grid.
A nonzero value is a nonzero coefficient of $F$.
If $F$ vanishes on the grid, applying the reconstruction maps proves that $F$ is formally zero.
The local relation checks alone would not prove this last statement, which is why the test on the final grid is essential.
This proves (iii).

The cost of Steps 1 to 5 is polynomial in the quantities listed in (iv): each step handles lists of length at most $(wL)^b$ and arrays of length at most $t^h$ for every query cell and every layout, and evaluates the networks at explicit assignments.
\end{proof}

\begin{remark}\label{src:7.4:rem1}
For a fixed cap on the number of external bonds, one can find candidate pieces by deleting up to that many edges of each tree, enumerating the connected components of scope at most $h$, and selecting cells contained in a component of every tree.
The number of local candidates is polynomial in the tree size times $2^h$.
One then greedily selects disjoint cells with the largest measured ratio $N_C/\rho_C$.
In terms of the logarithmic saving in volume, which is $\sum_{C}\log(N_C/\rho_C)$, this is at least a $1/h$ approximation to the best disjoint collection among those candidates, because one chosen cell intersects at most $h$ members of an optimal disjoint family.
These are concrete selection costs.
They are not a promise that arbitrary network layouts admit enough useful cells.
\end{remark}

\subsection{The integral lattice of coefficient relations}
\label{sec:src:7.5}

The rest of this section changes the question.
So far we built quotients for circuits with a prescribed structure.
We now take an arbitrary circuit whose polynomial is divisible by $M$ and ask what a short proof of this fact can look like.
We study one family of proof formats, in which the proof is an algebraic object attached to the circuit.

The simplest proof of this kind is a point.
Declare some of the integer constants of the circuit adjustable and replace them by parameters $z_1,\dots,z_r$.
The circuit becomes a template $C(X;z)$, and the original circuit is the specialization $C(X;a)$ at an integer point $a$.
Suppose we find an integer point $a'\equiv a\pmod M$ at which the template vanishes identically.
Every coefficient of $C(X;a)$ is congruent modulo $M$ to the corresponding coefficient of $C(X;a')$, which is zero.
So the point $a'$ proves that $C(X;a)$ is a formal zero modulo $M$.
We think of $a'$ as a lift of the modular identity to an identity in characteristic zero.

Evaluation at $a'$ is a linear functional on polynomials in the parameters.
It kills the coefficients of the template, and it agrees with evaluation at $a$ modulo $M$.
The proof above uses nothing else.
A normalized moment, defined below, is an integral linear functional with these two properties, whether or not it is the evaluation at a point.
In this subsection we determine when such a functional exists.
The answer is governed by a lattice of integer relations between the coefficients of the template, and it depends on the choice of parameters.
The reason to look for certificates of this kind is that an identity over the integers can be tested, by the positive norms of \cref{sec:src:5}, while an identity modulo $M$ cannot.
A lift moves the question from the second setting to the first.
Functionals are admitted in place of points because the argument uses only the two linear properties just stated.

We now set up the notation.
Let $C(X;z)$ be an ordinary division-free integer circuit template with adjustable scalar parameters $z=(z_1,\dots,z_r)$ and a prescribed integral specialization $a$.
The inputs of the circuit are the parameters and the variables $X$ of the polynomial, which we call native variables.
The integer constants that remain in the circuit are fixed literals, and they are not adjustable.
Suppose that the degree in the native variables, the native degree, is bounded by $d$, and that the degree in the adjustable parameters is bounded by $\Delta$.
For each native monomial $X^\alpha$, put $P_\alpha(z)=[X^\alpha]\,C(X;z)$.
This is a polynomial in $z$ with integer coefficients, and $P_\alpha(a)$ is the coefficient of $X^\alpha$ in the original circuit.

To allow points with a denominator, we write a parameter point near $a$ as $a+y/V$ and clear the denominator.
We introduce the homogeneous coefficient rows
\[
  H_\alpha(V,y)=V^{\Delta}P_\alpha(a+y/V),\qquad
  W=\spn_{\Q}\{H_\alpha\},\qquad
  L=W\cap\Z[V,y]_{\Delta}.
\]
Homogenization is a polynomial operation.
The quotient of symbols $y/V$ in the display is notation and not a division gate.
Each $H_\alpha$ is a homogeneous polynomial of degree $\Delta$ in $V,y_1,\dots,y_r$ with integer coefficients.
Here $\Z[V,y]_{\Delta}$ is the group of all such polynomials.
It is a free abelian group with the monomials of degree $\Delta$ as a basis, and we call it the homogeneous lattice of degree $\Delta$.
The space $W$ is the rational span of the rows, and $L$ is the lattice of its integral points.
The lattice $L$ contains the integer span of the rows and can be larger.
We denote evaluation at $(V,y)=(1,0)$ by $\epsilon$.
Thus $\epsilon(H_\alpha)=P_\alpha(a)$, and on monomials $\epsilon$ takes the value one at $V^{\Delta}$ and zero elsewhere.

\begin{definition}\label{src:7.5:def1}
A normalized integral moment is an integral functional $\lambda$ on the homogeneous lattice of degree $\Delta$ which vanishes on $W$ after rational extension and is congruent to $\epsilon$ modulo $M$ on every monomial.
\end{definition}

A normalized integral moment certifies the divisibility.
Each row $H_\alpha$ is an integer combination of monomials, so $P_\alpha(a)=\epsilon(H_\alpha)\equiv\lambda(H_\alpha)=0\pmod M$.
The lifts described above are examples.
If integers $v\equiv 1$ and $y^0\equiv 0\pmod M$ satisfy $H_\alpha(v,y^0)=0$ for all $\alpha$, then evaluation at $(V,y)=(v,y^0)$ is a normalized integral moment, and it corresponds to the rational point $a+y^0/v$.

The next lemma says when a normalized integral moment exists.
The condition involves all integral points of the rational span of the rows.
It is therefore stronger than the divisibility of the coefficients $P_\alpha(a)$, which only concerns the rows themselves.

\begin{lemma}\label{src:7.6}
A normalized integral moment exists if and only if $\epsilon(L)\subseteq M\Z$.
In particular, the divisibility by $M$ of the coefficients of $C(X;a)$ need not suffice for this certificate with fixed parameters.
\end{lemma}

\begin{proof}
The lattice $L$ is saturated in the homogeneous lattice, which is free of finite rank: if a nonzero integer multiple of an integral vector belongs to $W$, then the vector belongs to $W$, because $W$ is a rational subspace.
A saturated subgroup of a free abelian group of finite rank is a direct summand, by the Smith normal form.
Write the ambient lattice as $L\oplus K$.

Suppose that $\epsilon(L)\subseteq M\Z$.
Take $\lambda=0$ on $L$ and $\lambda=\epsilon$ on $K$.
This functional is integral.
It vanishes on $L$, hence on $W$ after rational extension, since $L$ spans $W$ over $\Q$.
A monomial decomposes as $l+k$ with $l\in L$ and $k\in K$, and its value under $\lambda$ is $\epsilon(k)=\epsilon(l+k)-\epsilon(l)$, which is congruent modulo $M$ to its value under $\epsilon$.
This gives the required congruence.

Conversely, let $\lambda$ be a normalized integral moment and let $l\in L$.
Since $l$ is an integer combination of monomials, $\lambda(l)\equiv\epsilon(l)\pmod M$, and $\lambda(l)=0$ because $l\in W$.
So any such $\lambda$ gives the divisibility on $L$.

The last assertion is shown by \cref{src:7.5:ex1} below.
\end{proof}

\begin{example}\label{src:7.5:ex1}
For a concrete obstruction, take the native variables $x$ and $y$, the template
\[
  C=z_0(x+y)^p+z_1x^p+z_2y^p,
\]
the specialization $a=(1,-1,-1)$, and $M=p$.
Here $\Delta=1$, and we write $y_0,y_1,y_2$ for the centered parameters, which are not to be confused with the native variable $y$.
The native mixed coefficient, that of $x^{p-1}y$, is $pz_0$.
After division by $p$ in the rational span it supplies the rational row $z_0$, whose centered homogeneous version is $V+y_0$.
This polynomial is integral and evaluates to $1$ under $\epsilon$.
It belongs to the saturated row lattice $L$ while failing the divisibility test.
The specialized polynomial $(x+y)^p-x^p-y^p$ really is zero modulo $p$, but no normalized moment exists for this fixed scalar parameterization.
\end{example}

\begin{remark}\label{src:7.5:rem1}
The set of normalized integral moments is not bounded.
Still, whenever a moment exists, there is one of bounded bit length.
A moment is an integer vector, with one entry for each monomial, that solves the linear equations $\lambda(H_\alpha)=0$ and the congruences.
Choose independent coefficient rows, and choose pivot columns for which the square minor has a nonzero determinant $b$.
Starting from one integral solution, reduce its free entries modulo $M\abs{b}$, and solve for the pivot entries exactly.
Cramer's rule preserves their integrality and their residues: $b$ times the inverse of the minor is an integer matrix, so a change of the free entries by multiples of $M\abs{b}$ changes the pivot entries by integer multiples of $M$.
If the ambient lattice has $N$ monomials and the rows have bit height $H$, this gives bit length $O(N(H+\log(2N))+\log M)$ for each moment value.
The existence of a solution of finite size is thus not in question.
The cost lies in the dependence on $N$.
\end{remark}

\subsection{Lift algebras and moment certificates}
\label{sec:src:7.6}

Between a point and a general moment there is a natural intermediate kind of certificate.
The parameters take their values in a finite free algebra over $\Z$, that is, in a ring $A$ that is free of finite rank as a module over $\Z$.
Such an algebra may contain nilpotent elements and zero divisors, and the denominator need not be invertible in it.
One may hope that this freedom produces certificates where integer points fail.
We show in this subsection that it does not remove the obstruction of \cref{src:7.6}: a certificate in a finite free algebra exists under the same condition as a normalized moment.
We also show that the rank of the algebra is tied to the ranks of certain matrices attached to a moment.

\begin{definition}\label{src:7.6:def1}
A lift certificate for the template $C(X;z)$ at $a$ modulo $M$ consists of a finite free algebra $A$ over $\Z$, a common denominator $V\in A$, numerator values $U_1,\dots,U_r\in A$, an element $e\in A$, and an integral linear form $\ell\colon A\to\Z$.
It is required that
\begin{equation}\label{eq:src:7.2}
\begin{gathered}
  e(U_i-a_iV)\in MA,\qquad eH_\alpha(V,U-aV)=0\quad\text{for every }\alpha,\\
  \ell(eV^{\Delta})\ \text{is a unit modulo }M .
\end{gathered}
\end{equation}
The rank of the certificate is the rank of $A$ over $\Z$.
\end{definition}

The elements $V$, $U_i$ and $e$ are multiplied and substituted into polynomials as in a commutative ring, and every algebra constructed below is commutative.
The first condition says that the point $U/V$ reduces to $a$ modulo $M$ on the part of $A$ selected by $e$.
The second says that the template vanishes there, since $H_\alpha(V,U-aV)=V^{\Delta}P_\alpha(U/V)$ formally.
The third excludes the trivial choice $e=0$.
The formulas \eqref{eq:src:7.2} express the mathematical certificate.
What a verifier checks is the circuit with denominators cleared, evaluated in $A$, and not an expansion of all coefficients.
There is no requirement that $V$ be a unit, and the language permits nilpotents and zero divisors.

\begin{definition}\label{src:7.6:def2}
Let $\lambda$ be a normalized moment.
For $0\le k\le\Delta$, the pairing
\[
  (P,Q)\longmapsto\lambda(PQ),\qquad \deg P=k,\quad\deg Q=\Delta-k,
\]
between homogeneous forms in $(V,y)$ is the catalecticant of $\lambda$ of grade $k$.
We let $h_k$ be its rank over $\Q$, and we put $R_\lambda=\sum_{k=0}^{\Delta}h_k$.
\end{definition}

For the evaluation at a point, $\lambda(PQ)=\lambda(P)\lambda(Q)$ and every $h_k$ is at most one.
The ranks $h_k$ measure how far a moment is from such an evaluation.
The theorem shows that they also measure the size of lift certificates, in both directions.

\begin{theorem}\label{src:7.7}
The condition of \cref{src:7.6} is equivalent to the existence of a finite free algebra certificate \eqref{eq:src:7.2}, without a cap on the rank.
Every such certificate of rank $R$ induces a normalized moment with $h_k\le R$ for all $k$.
Conversely, any feasible moment induces a certificate of rank $2R_\lambda$ with a common denominator, with basis and multiplication table of bit lengths polynomial in $R_\lambda$, the moment heights and the numerical template parameters.
\end{theorem}

A certificate gives a moment by substituting the elements of the algebra into a form and applying $\ell$.
For the converse we start from the polynomial ring $\Z[V,y]$ and divide out everything that the moment cannot detect.
In the quotient $B$ the rows vanish, and $\lambda$ becomes a linear form on the top degree.
What $B$ lacks is the congruence in \eqref{eq:src:7.2}, because $y_i$ need not be divisible by $M$ in $B$.
We repair this by adjoining to $B$ a module $E$ of square zero.
The module $E$ is a copy of $B$, enlarged just enough to contain the elements $y_i/M$, and $e$ is the unit of this copy.

\begin{proof}
By \cref{src:7.6} the condition there is equivalent to the existence of a normalized integral moment.
So the first assertion follows from the other two, which we now prove.

From a certificate to a moment.
Given the algebra witness, choose an integer $u$ with $u\,\ell(eV^{\Delta})\equiv 1\pmod M$.
For a homogeneous form $Q$ of degree $\Delta$ define
\[
  \lambda(Q)=u\,\ell\bigl(e\,Q(V,U-aV)\bigr),
\]
where the elements $V$ and $U_i-a_iV$ of $A$ are substituted for the variables $V$ and $y_i$.
This is an integral functional.
It annihilates all rows by the second condition in \eqref{eq:src:7.2}.
Hence it annihilates their rational span: if $l\in L$, then a nonzero integer multiple of $e\,l(V,U-aV)$ is zero, and so is the element itself, because the algebra is torsion-free.
Any monomial that contains some $y_i$ is sent to $e$ times a product with the factor $U_i-a_iV$.
By the first condition this lies in $MA$, so the monomial contributes a multiple of $M$, whereas $V^{\Delta}$ contributes one modulo $M$.
Thus the functional is normalized.
Each grade pairing factors through multiplication in $A\otimes\Q$:
\[
  \lambda(PQ)=u\,\ell\bigl(e\cdot P(V,U-aV)\cdot Q(V,U-aV)\bigr),
\]
so the pairing is the composition of two substitution maps into $A\otimes\Q$ with a bilinear form on $A\otimes\Q$.
This space has dimension $R$, which gives the rank bound $h_k\le R$.

A variant of the lift language gives each parameter its own denominator.
A product of different denominators reduces to the argument just given: one replaces the denominators by their product and uses the corresponding cleared numerators.
No division by a nilpotent is involved.

From a moment to a certificate.
Let $\lambda$ be a normalized integral moment.
Set $F=\Z[V,y]$, write $F_k$ for its part of degree $k$, and let
\[
  I_k=\{P\in F_k:\ \lambda(PQ)=0\text{ for every }Q\in F_{\Delta-k}\}\quad\text{for }k\le\Delta,
\]
and $I_k=F_k$ above that.
The direct sum $I$ of the $I_k$ is an ideal, since multiplication by a homogeneous form $G$ may be transferred to the complementary test factor: $\lambda((PG)Q)=\lambda(P(GQ))$.
Each degree kernel is saturated, because $\lambda(nPQ)=0$ with $n\neq 0$ forces $\lambda(PQ)=0$.
Therefore $B=F/I$ is a finite free graded algebra, and its graded ranks are the ranks $h_k$ of the pairings.
Since $I_{\Delta}$ is the kernel of $\lambda$, the coefficient rows, which have top degree, are zero in $B$, and $\lambda$ induces an injective linear form on the top grade $B_{\Delta}$.

Inside $B\otimes\Q$ form the lattice
\[
  E=B+M^{-1}(y_1,\dots,y_r)B .
\]
It is stable under multiplication by $B$.
It lies between $B$ and $M^{-1}B$, so it is free of the same finite rank as $B$.
It need not be a subalgebra.
Form the square-zero extension $A=B\oplus E$, with multiplication
\[
  (b,u)(c,v)=(bc,\;bv+cu).
\]
This is a commutative ring with unit $(1,0)$, free of rank $2R_\lambda$.
Take $V$ and $y_i$ in the first summand, $U_i=a_iV+y_i$, and $e=(0,1_B)$.
Then $e(U_i-a_iV)=ey_i=(0,y_i)$, which belongs to $MA$ because $y_i=M\cdot M^{-1}y_i$ lies in $ME$.
Also $eH_\alpha(V,U-aV)=(0,H_\alpha)$, and this is zero since the coefficient rows vanish in $B$.
Define $\ell$ to be zero on $B$ and on all but the top grade of $E$, and to be the form induced by $\lambda$ on the top grade of $E$.
It is integral on $E$ because $\lambda$ is divisible by $M$ on monomials that contain a $y_i$, so that $\lambda$ takes integer values on $M^{-1}y_iF_{\Delta-1}$.
Finally
\[
  \ell(eV^{\Delta})=\lambda(V^{\Delta})\equiv 1\pmod M .
\]
So \eqref{eq:src:7.2} holds, with the common denominator $V$.

The bit bound.
Embed each graded quotient $B_k$ into $\Z^{h_k}$ by evaluating against $h_k$ independent complementary monomials, that is, by $P\mapsto(\lambda(PQ_s))_s$ for suitable monomials $Q_s$ of degree $\Delta-k$.
The image lattice contains the rows of a square generating minor, whose determinant has bit size $O(h_k(H+\log(2h_k)))$ when the moment heights are $H$.
Hermite bases for this lattice and for $ME_k$ have coordinates bounded by the corresponding index determinants.
We represent the basis elements rationally in independent monomial columns, using the inverse of the selected minor.
Products of basis elements, converted back with these bases, are integral, and they have polynomial bit length by determinant bounds in the charged dimensions.
The construction shows that a compact table exists when the moment ranks are small.
It is not a fast algorithm for discovering the independent monomials from an arbitrary circuit.
\end{proof}

\begin{remark}\label{src:7.6:rem1}
Adding geometric flexibility to the certificate cannot defeat an obstruction that is linear and lies in the integral lattice.
In the other direction, the square-zero algebra shows that a lift to parameter points in characteristic zero is unnecessary.
The price of a certificate is the rank of a moment functional, and the dimension of the original parameter space does not account for it.
\end{remark}

\subsection{Position tagging of parses}
\label{sec:src:7.7}

The obstruction of \cref{src:7.6} belongs to a template, that is, to a choice of which constants of a circuit are adjustable.
It is not a property of the polynomial.
In \cref{src:7.5:ex1} the single parameter $z_0$ multiplies all the mixed monomials at once, and this ties their rows together.
There is a way around the obstruction of a fixed template.
We replace the scalar choices in a circuit by more informative scalar parameters, while the polynomial obtained on specialization stays the same.
The template built below has one parameter for every choice the circuit can make at every position of a monomial that it multiplies out.
Each way of producing a monomial then has a marker of its own, different coefficient rows have no monomial in common, and the condition of \cref{src:7.6} reduces to the divisibility of the coefficients.

We describe the construction for an ordinary integer circuit that is homogeneous of positive degree $d$.
As in \cref{sec:src:5.3}, every gate has a degree: a native variable has degree one, an integer constant has degree zero, a sum or difference combines two gates of equal degree, and a product adds the degrees of its children.
We call a gate of degree zero a scalar and a gate of positive degree a positive gate.

A positive gate is of one of three kinds.
It is a native leaf, or it is a product of two positive gates, or it is obtained from gates of the first two kinds by additions, subtractions and multiplications by scalars.
Gates of the first two kinds are called base gates.
The gates of the third kind form linear regions.
All gates of a linear region have the same degree, and each of them is an integer combination of base gates of that degree.
We absorb the scalars and the linear regions into the integer coefficients of these combinations.
After this compression every positive gate $g$ carries a list of base choices $q$, each with an integer coefficient $c_{g,q}$, such that
\[
  F_g=\sum_q c_{g,q}\,F_q ,
\]
where $F_q$ is a native variable or the product of two positive gates.
The coefficients are obtained by propagating linear combinations through each region.
This takes a number of steps polynomial in the size of the circuit.
The coefficients may be long integers, since scalars are computed by subcircuits, and their bit lengths are charged explicitly.

A parse of the circuit chooses a base choice at the output gate, then a base choice at each of the two factors whenever the chosen base is a product, and so on until native leaves are reached.
A parse is thus a binary tree.
Its weight $w(\tau)$ is the product of the coefficients of the base choices made in the parse $\tau$, and its native monomial $m(\tau)$ is the product of the variables at its leaves.
Expanding the circuit gives $F=\sum_\tau w(\tau)\,m(\tau)$.
We order the leaves of a parse from left to right, with the leaves of the first factor of a product before those of the second, and we number them $1,\dots,d$.
A node of the parse whose gate has degree $k$ then covers an interval of $k$ consecutive positions.

\begin{definition}\label{src:7.7:def1}
Position tagging replaces the compressed circuit by the following template.
For each positive gate $g$ and each possible interval $I\subseteq[d]$ of consecutive native leaf positions of the appropriate length $\deg g$, make a clone $(g,I)$.
At that clone, replace the scalar $c_{g,q}$ of each retained base choice $q$ by a distinct parameter $z_{g,I,q}$.
At a product, split $I$ into two consecutive child intervals whose lengths are the degrees of the two factors, and use the clones of the factors on these intervals.
At a leaf the interval has length one.
The template is the clone of the output gate on the interval $[1,d]$, and its prescribed specialization gives $z_{g,I,q}$ the value $c_{g,q}$.
We call it the tagged template.
The marker monomial of a parse is the product of the parameters $z_{g,I,q}$ over its nodes, where $g$, $I$ and $q$ are the gate, the interval and the base choice at the node.
A circuit together with its tagged template is called a tagged source.
\end{definition}

The theorem says that position tagging removes the obstruction for every circuit.
It gives no bound on the size of the resulting certificate, and \cref{sec:src:7.8} shows that none can be expected in general.

\begin{theorem}\label{src:7.8}
A homogeneous ordinary integer circuit of positive degree $d$ admits a parameter template that preserves degrees, has polynomial gate size and parameter degree $2d-1$, and whose specialization is the original circuit.
The lengths of the scalar coefficients of the linear regions are charged.
Its native coefficient rows in the uncentered parameters have disjoint monomial supports with coefficients one.
Thus every formal modular zero of this template admits a normalized integral moment and a finite free lift certificate.
The conclusion is qualitative; no universal certificate of small rank follows.
\end{theorem}

In the statement, the native coefficient rows are the polynomials $P_\alpha(z)$ of \cref{sec:src:7.5}, and the uncentered parameters are the parameters $z$ themselves, as opposed to the centered parameters $y=z-a$.
The proof shows that the tagged template has these properties.
The main point is that a marker monomial determines its parse, because the intervals at the nodes of a parse tell which node is a child of which.

\begin{proof}
The template.
We absorb the scalars of degree zero and the linear regions of constant degree into integer scalar coefficients of native leaves or of binary products with two positive children, as described above.
Linear propagation within a region is polynomial in the size of the source, with the bit costs of the scalars charged explicitly.
From the compressed circuit we form the tagged template of \cref{src:7.7:def1}.
The number of clones and the base lists have polynomial size in the original description and $d$, since there are at most $d$ intervals of a given length.
Specialization at the prescribed values returns the compressed coefficients of the linear regions, so the specialized template computes the polynomial of the original circuit.
Every clone is homogeneous of the degree of its gate in the native variables, for all values of the parameters.
So the template preserves degrees.

Parses and markers.
A parse tree has $d$ leaves of degree one and $d-1$ nodes that are binary products of positive gates.
Its marker monomial chooses one parameter at each node, so it has degree $2d-1$, and this is the parameter degree of the template.
Along a path from a node to a proper ancestor the intervals are strictly nested, because both children of a product have positive degree, and the intervals of two siblings are disjoint.
So the nodes of a parse have distinct intervals.
The root marker is the one with the interval $[1,d]$.
It gives the base choice at the output, and with it the two child intervals.
The markers on these intervals give the base choices of the children, and so on.
The root marker and the successive child markers thus recover the entire ordered parse.
In particular, no two parses give the same marker monomial.

The rows.
Expanding the template gives
\[
  C(X;z)=\sum_\tau\mu(\tau)\,m(\tau),
\]
where $\mu(\tau)$ is the marker monomial of the parse $\tau$.
Each parse gives a single native monomial.
The row $P_\alpha(z)$ is therefore the sum of the markers of the parses with native monomial $X^\alpha$.
A marker monomial appears with coefficient one in just its own native coefficient row.
This is the third assertion of the theorem.

The lattice condition.
The row lattice is primitive: an integer polynomial that is a rational combination of the rows is an integer combination of the rows.
Indeed, reading the coefficient of any one monomial that is exclusive to a row recovers the coefficient of that row in the combination.
Homogenization and the integral change of variables $z_i=y_i+a_iV$ preserve this property.
In detail, each row is homogeneous of degree $\Delta=2d-1$ in $z$, so $H_\alpha(V,y)=P_\alpha(y+aV)$.
The substitution $z_i\mapsto y_i+a_iV$, $V\mapsto V$ is an isomorphism of graded rings from $\Z[V,z]$ onto $\Z[V,y]$, and the forms of degree $\Delta$ in $z$ alone are a direct summand of the forms of degree $\Delta$ in $(V,z)$.
Hence the lattice $L$ of \cref{sec:src:7.5} is the integer span of the homogeneous rows $H_\alpha$, and $\epsilon(L)$ is generated by the numbers $\epsilon(H_\alpha)=P_\alpha(a)$.
A formal modular zero gives the divisibility of these row evaluations by $M$.
Hence \cref{src:7.6} applies and gives a normalized integral moment, and \cref{src:7.7} turns it into a finite free lift certificate.

An explicit moment.
More explicitly, use the monomials in $V$ and the uncentered parameters as a basis of the homogeneous lattice.
Start with evaluation at the prescribed values, which is $\epsilon$.
In each nonempty native row choose one marker monomial, and subtract the specialized coefficient $P_\alpha(a)$ of that row from the moment value at this monomial.
The changes are multiples of $M$, so the new functional $\lambda$ is congruent to $\epsilon$ modulo $M$ on the whole lattice.
The changes eliminate every row independently: the supports are disjoint, so $\lambda(H_\alpha)=\epsilon(H_\alpha)-P_\alpha(a)=0$.
There is no assertion that these choices can be enumerated in subdense time, that is, faster than by listing all the rows.
The moment values have bit lengths bounded in terms of the degree and the heights of the scalars.
The resulting rank may still be dense.
\end{proof}

\subsection{An exponential rank lower bound for a tagged source}
\label{sec:src:7.8}

Position tagging guarantees that a moment exists.
We now show that it can be forced to be large.
For the family of identities below, every normalized moment of the tagged template has a catalecticant whose rank is exponential in the degree, and so every lift algebra for this template is exponentially large.
The family is the simplest kind of identity that holds modulo $p$ and fails over $\Z$: the $p$-th power of a product of linear forms is compared with the product of the same forms in which every variable is raised to the $p$-th power.

Let $p$ be a prime divisor of $M$, let $c=M/p$, and for each $j=1,\dots,m$ let
\[
  L_j=\sum_{i=1}^{r}X_{ji}\qquad\text{and}\qquad Q_j=\sum_{i=1}^{r}X_{ji}^{p} .
\]
In this subsection and the next, $L_j$ and $Q_j$ denote these polynomials.
We use the ordinary homogeneous source
\[
  F=c\left[\Bigl(\prod_{j=1}^{m}L_j\Bigr)^{p}-\prod_{j=1}^{m}Q_j\right].
\]
Its degree is $d=pm$, and its number of native variables is $t=mr$.
The circuit has two branches.
The first branch multiplies $p$ copies of the list $L_1,\dots,L_m$ along a fixed binary product tree.
The second branch multiplies $Q_1,\dots,Q_m$ along a fixed binary product tree, where each $X_{ji}^p$ is itself a fixed product of $p$ leaves.
The output is the first branch times the literal root coefficient $c$ plus the second branch times the literal root coefficient $-c$.

We apply position tagging to this circuit, and we retain only the base choices that are reachable and have nonzero coefficients.
So for $m\ge 2$ the output gate has two base choices, the roots of the two branches, with coefficients $c$ and $-c$; for $m=1$ the second branch is the sum $Q_1$, and its $r$ terms are base choices of the output gate with coefficient $-c$.
Each occurrence of a form $L_j$ has the $r$ base choices $X_{j1},\dots,X_{jr}$, each $Q_j$ has the $r$ base choices $X_{j1}^p,\dots,X_{jr}^p$, and every other positive gate has a single base choice.
This pruning is a real hypothesis.
Adding base choices with artificial zero coefficients leaves the polynomial unchanged, but it can change the rank of the certificates.
We refer to the source $F$ with this template as the pruned tagged source.

\begin{theorem}\label{src:7.9}
The source above is a formal zero modulo $M$.
Every feasible normalized moment $\lambda$ of the indicated tagged template satisfies
\[
  h_{d-1}(\lambda)\ge\frac{r^m}{(p!)^m}.
\]
Every finite free lift algebra for this template has at least the same lower bound on its rank.
At fixed $d$ and $p=2$ this is $\Omega_d(t^{d/2})$, and a full multiplication table has $\Omega_d(t^{3d/2})$ coordinates.
\end{theorem}

The idea of the proof is as follows.
A parse of the first branch picks one variable in each of the $pm$ linear forms, so the values of $\lambda$ on the markers of these parses form a table $A$ indexed by arrays of labels.
The congruence in the definition of a moment makes every entry of $A$ nonzero.
The vanishing of $\lambda$ on the rows says that $A$ sums to zero over the arrays that give the same native monomial, except when the monomial is a product of pure $p$-th powers, where the second branch enters.
Arrays with the same native monomial are permuted by the group that reorders the $p$ copies of each linear form.
Summing $A$ over this group therefore leaves a table supported on very few arrays, and a suitable flattening of that table is a matrix of rank $r^m$ with one nonzero entry in each row.
On the other hand, each of the $(p!)^m$ summands is a submatrix of one catalecticant of $\lambda$.

\begin{proof}
The formal zero.
The Frobenius identity modulo $p$ gives $L_j^p\equiv Q_j\pmod p$ for each $j$, hence $\prod_j L_j^p\equiv\prod_j Q_j\pmod p$.
So the bracket in the definition of $F$ is divisible by $p$, and $F$ is divisible by $cp=M$.

The table $A$.
We work in the uncentered homogeneous parameters.
They are obtained from the centered ones by an invertible integral homogeneous change of coordinates, so the catalecticant ranks can be computed in the basis of monomials in $V$ and the uncentered parameters.
The parses of the first branch are indexed by arrays $\alpha\in[r]^{p\times m}$.
The entry $\alpha_{kj}$ gives the label selected in the linear form $L_j$ of the $k$-th copy.
We call the column $(\alpha_{1j},\dots,\alpha_{pj})$ the $j$-th block of $\alpha$.
Write $Z_{k,j,i}$ for the parameter of the tagged template at the occurrence of $L_j$ in the $k$-th copy and the base choice $X_{ji}$.
The marker monomials of these parses have the form
\[
  T_\alpha=K\prod_{k=1}^{p}\prod_{j=1}^{m}Z_{k,j,\alpha_{kj}},
\]
where $K$ is the fixed product of the $d-1$ internal markers.
Their original evaluation is $c$, since the root coefficient is $c$ and all other coefficients are one.
Set $A(\alpha)=\lambda(T_\alpha)$.
Since $\lambda$ is congruent to $\epsilon$ modulo $M$ on the whole lattice, $A(\alpha)\equiv c\pmod M$.
As $0<c<M$, the integer $A(\alpha)$ is nonzero.
Call an array uniform when each of its blocks is constant.
The parses of the second branch make one pure choice in each block, so their native monomials are those of the uniform arrays, and their evaluated coefficient is $-c$.

Symmetrization.
We symmetrize $A$ by independent permutations of the $p$ copies in each block $j$.
That is, the group $(S_p)^m$ acts on arrays by permuting the entries within each block, and we put
\[
  \bar A(\alpha)=\sum_{\sigma\in(S_p)^m}A(\sigma\alpha).
\]
The native monomial of $T_\alpha$ is $\prod_{k,j}X_{j,\alpha_{kj}}$.
Two arrays give the same native monomial when and only when they lie in the same orbit.
Let $\alpha$ be a nonuniform array.
Its orbit coincides with the set of parses of the first branch in its native coefficient row, and every array of the orbit is hit by the same number of group elements, the order of a stabilizer.
The second branch contributes nothing to that row, and by the pruning there are no other parses.
Since $\lambda$ annihilates the row, the symmetrization $\bar A(\alpha)$ is zero.
On a uniform array every group element fixes $\alpha$, so the symmetrization is $(p!)^mA(\alpha)$, which is nonzero.

We flatten the symmetrized table into a matrix.
Its rows are indexed by the $m$ labels of the first copy, and its columns by the labels of all the other copies.
A row is given by labels $(i_1,\dots,i_m)$, and its only nonzero entry is at the column in which every other copy carries the same labels.
Distinct rows have their nonzero entries in distinct columns.
So the rank of this matrix is exactly $r^m$.

Comparison with a catalecticant.
For every fixed permutation tuple $\sigma$, the flattening of the table $\alpha\mapsto A(\sigma\alpha)$ is a submatrix of the same catalecticant, the one of grade $d-1$.
To see this, split $K=K_LK_R$ into monomials of degrees $d-1-m$ and $m$ respectively.
In $T_{\sigma\alpha}$, put on the row side the monomial $K_L$ and the $m$ variable markers that carry the labels of the first copy of $\alpha$.
The remaining $(p-1)m$ variable markers and $K_R$ form the column side, of degree $d$.
The row side has degree $d-1$, and the column side has the complementary degree $\Delta-(d-1)=d$.
Distinct row labels give distinct monomials on the row side, and distinct column labels give distinct monomials on the column side.
So these are distinct monomials of the homogeneous pairing, and the entry $A(\sigma\alpha)=\lambda(T_{\sigma\alpha})$ is the value of the pairing on them.
Each of the $(p!)^m$ flattenings therefore has rank at most $h_{d-1}$.
By the subadditivity of rank, the symmetrized flattening has rank at most $(p!)^mh_{d-1}$.
Together with the previous paragraph this gives $r^m\le(p!)^m\,h_{d-1}(\lambda)$.

Consequences.
By \cref{src:7.7}, a lift certificate of rank $R$ for this template induces a normalized moment with $h_{d-1}\le R$, so the same lower bound holds for $R$.
For $p=2$ we have $m=d/2$ and $r=2t/d$, so the bound is $(t/d)^{d/2}$, which is $\Omega_d(t^{d/2})$ for fixed $d$.
A multiplication table of an algebra of rank $R$ has $R^3$ coordinates.
\end{proof}

\begin{remark}\label{src:7.8:rem1}
\Cref{src:7.9} is not a lower bound on every certificate of the same modular identity.
It says that even the best finite free moment algebra for one particular faithful grammar, the tagged template in which markers determine parses, may be expensive.
A different proof representation may use structure that is invisible to the catalecticants.
\end{remark}

\subsection{An orbit certificate}
\label{sec:src:7.9}

The structure in question is the symmetry that the proof of \cref{src:7.9} exploited.
A moment can be given by a rule that refers to the permutations of the $p$ copies.
The rule is short, and so is the proof that the moment kills every row, although the table of the moment has large rank.
The large object is never built.

The rule rests on a function on $p$-tuples.
For each ordered $p$-tuple $u$ of labels, let $N(u)$ be the size of its orbit under permutation of the $p$ entries, that is, the number of tuples with the same multiset of entries.
Define $\phi(u)=1$, except on the sorted representative of a nonconstant orbit, where $\phi(u)=1-N(u)$.
If $u$ has $\mu_i$ entries equal to $i$, then $N(u)=p!/\prod_i\mu_i!$.
Since $p$ is prime, every nonconstant orbit has size divisible by $p$, because then every $\mu_i$ is less than $p$, while a constant orbit has size one.
Thus $\phi\equiv 1\pmod p$, and the sum of $\phi$ over a nonconstant orbit is $(N(u)-1)+(1-N(u))=0$, exactly over $\Z$.

The theorem uses this rule twice: for the source of \cref{src:7.9}, and for every identity of the same Frobenius type obtained from a circuit.
In both cases it also gives the quotient by $M$ as a small circuit.

\begin{theorem}\label{src:7.10}
For the pruned tagged source of \cref{src:7.9}, there is an integral normalized moment whose exact vanishing on the rows can be checked in polynomial time, and there is an ordinary quotient circuit of polynomial size for $F/M$, at fixed $p$.
More generally the same holds for
\[
  c\bigl(P^p-\Phi_p(P)\bigr),
\]
where $P$ is an ordinary circuit that is homogeneous of positive degree, and $\Phi_p(P)$ is its literal transform, which replaces each scalar coefficient and each native leaf by its $p$-th power while preserving the ordered base choices and the topology.
All scalar lengths and the checked tags are charged.
\end{theorem}

The literal transform is applied to the compressed circuit of \cref{sec:src:7.7}.
Each coefficient $c_{g,q}$ becomes $c_{g,q}^p$ and each native leaf $X_v$ becomes $X_v^p$, so that $\Phi_p(P)=\sum_\tau w(\tau)^p\,m(\tau)^p$, the sum being over the parses of $P$.
For $P=\prod_j L_j$ the literal transform is $\prod_j Q_j$, so the source of \cref{src:7.9} has this form.
The proof gives the moment and the quotient separately, first for the product example and then in general.

\begin{proof}
The moment in the product example.
We define $\lambda$ on the monomials in $V$ and the uncentered parameters.
Assign to $T_\alpha$ its original evaluation $c$ times the product of the independent multipliers $\phi$ on the $m$ blocks:
\[
  \lambda(T_\alpha)=c\prod_{j=1}^{m}\phi(\alpha_{1j},\dots,\alpha_{pj}).
\]
On all other monomials $\lambda$ is the evaluation at the prescribed values, unchanged.
Distinct arrays have distinct marker monomials, so this is a well defined integral functional.
The congruence holds modulo $cp=M$: the product of the multipliers is congruent to $1$ modulo $p$, so $\lambda(T_\alpha)\equiv c\pmod{cp}$.
Consider a native coefficient row.
If it is nonuniform, its parses are the arrays of one orbit of $(S_p)^m$, which is a product of orbits of the blocks, and at least one block orbit is nonconstant.
The sum of $\lambda$ over the row is $c$ times the product over the blocks of the sums of $\phi$ over the block orbits, and this is zero.
On a uniform row there is one array, its multiplier is one, and the parse of the second branch, with value $-c$, cancels it.
So $\lambda$ is an integral normalized moment.
Its action on the rows is verified through the factor structure of the source and the orbit identity for $\phi$, which has fixed size for fixed $p$.
The verification does not enumerate the table of the moment, which has high rank by \cref{src:7.9}.

The quotient in the product example.
Let
\[
  D_j=\frac{L_j^p-Q_j}{p}.
\]
It is obtained by exact division of the local multinomial coefficients, and for fixed $p$ it has polynomially many monomials.
Telescoping gives
\[
  F/M=\sum_{j}D_j\prod_{i<j}Q_i\prod_{i>j}L_i^p ,
\]
because the $j$-th summand times $p$ replaces $L_j^p$ by $Q_j$ in a product whose earlier factors have been replaced already.

The moment for the general literal transform.
As in \cref{sec:src:7.7}, the linear regions of constant degree are compressed, and distinct base choices are kept distinct.
The parses of the transformed circuit correspond one to one to the original parses $\tau$, with weight $w(\tau)^p$ and native monomial $m(\tau)^p$.
In the first branch, an ordered $p$-tuple $(\tau_1,\dots,\tau_p)$ of original parses has weight $c\prod_i w(\tau_i)$ and native monomial $\prod_i m(\tau_i)$.
We apply the same orbit rule to the parse descriptions themselves, with any fixed order on descriptions to define sorted representatives.
The moment takes the value $c\prod_i w(\tau_i)\,\phi(\tau_1,\dots,\tau_p)$ on the marker monomial of the tuple, and the prescribed value elsewhere.
It is congruent to the evaluation modulo $cp=M$ as before.
Permuting a tuple changes neither its weight nor its native monomial.
So each nonconstant orbit cancels on its own, before the contributions of different native monomials are even combined.
A constant orbit $(\tau,\dots,\tau)$ has value $c\,w(\tau)^p$ and native monomial $m(\tau)^p$, and it cancels against the literal transformed parse of $\tau$ in the second branch, which has value $-c\,w(\tau)^p$.
Checking that the source has the specified correspondence between its two branches is polynomial in the size of the grammar.
Evaluating the moment at a given marker monomial amounts to decoding its parse and the orbit, which has fixed size.
No arbitrary moment oracle is trusted to act on the whole source.

The quotient in general.
Write $F_g$ for the value of a gate $g$, write $H_g$ for its literal transform, and recursively construct
\[
  D_g=\frac{F_g^p-H_g}{p}.
\]
At leaves $D_g=0$: a native leaf has $F_g=X_v$ and $H_g=X_v^p$, and a scalar $s$ has $H_g=s^p$.
Products obey
\[
  D_{uv}=D_uF_v^p+H_uD_v ,
\]
since $F_u^pF_v^p-H_uH_v=(F_u^p-H_u)F_v^p+H_u(F_v^p-H_v)$.
For a sum we use
\[
  D_{u+v}=D_u+D_v+\sum_{i=1}^{p-1}\frac{\binom{p}{i}}{p}\,F_u^{\,i}F_v^{\,p-i},
\]
which follows from the binomial expansion of $(F_u+F_v)^p$ and $H_{u+v}=H_u+H_v$.
All the divided binomial coefficients are ordinary integers.
Scalar signs are implemented as weighted additions in the compressed circuit, so that the transform raises the literal scalar coefficients, including a coefficient $-1$, to their $p$-th powers.
The construction retains sharing and has polynomial overhead for fixed $p$.
At the output it gives $P^p-\Phi_p(P)=pD$, and the quotient of $c(P^p-\Phi_p(P))$ by $M=cp$ is $D$.
This output is the exact integer quotient as an ordinary circuit, and not a division that is only promised coefficient by coefficient.
\end{proof}

\begin{remark}\label{src:7.9:rem1}
The proof languages of \cref{sec:src:7.5,sec:src:7.6,sec:src:7.7,sec:src:7.8,sec:src:7.9} illustrate why a small conventional circuit for a formal zero modulo $M$ does not necessarily supply a small moment matrix or multiplication table.
Conversely, the orbit construction above and the carry constructions of \cref{sec:src:7.2,sec:src:7.3} prove that large rank in that representation need not make exact division expensive.
The algorithms of this section operate on the structures that are supplied to them.
Neither their soundness nor their completeness, in the specified regimes, requires a general conjecture on identity testing over finite fields.
\end{remark}

\section{Mixed-cut identities on a fixed number of groups and exact division}
\label{sec:src:8}

\cref{sec:src:7} explained why the positive norm of \cref{sec:src:5} gives no zero test over a finite field, and it built exact quotients in two regimes.
The first was a circuit whose graph of coefficient states has a tree decomposition of small volume.
The second was a sum of products of which only a few have a nonzero residue at any one coefficient.

In this section the input is again a coefficient array written as a sum of products, and nothing is assumed about how the products overlap.
Each product factorizes along a partition of the coordinates, and different products may use partitions that have nothing to do with each other.
Sums of this kind come from circuits: the degree splitting of \cref{src:5.6} writes a syntactically set-multilinear circuit as a sum of products whose factors have types that partition the set of groups, and the partition changes from term to term.
We want to decide whether the sum is the zero array.
When it is not, we want a coordinate at which it is nonzero, and we call such a coordinate a witness.
When the entries are integers and the sum vanishes modulo a prime $p$, we want a circuit for the quotient by $p$.

If all products use the same partition, this is linear algebra on the factor tables, one block of the partition at a time.
This breaks down when the partitions differ.
A product has rank one when the array is flattened along its own partition, and it can have full rank when the array is flattened along another, as \cref{src:8:ex1} shows.
So no single flattening keeps all terms small.
The obvious method expands the sum, and this costs the size of the full array.

The main result is \cref{src:8.1}.
It gives a deterministic test whose cost is the size of the largest factor table of the input, multiplied by a factor that depends only on the number of terms and on the number of coordinates.
The test works over every field and returns a witness.
Over the integers it also builds the exact quotient by a prime.
In this section the number of coordinates may be fixed, and we display the dependence on it instead of hiding it in an unspecified polynomial.
The dependence is poor: the exponent carried by the number of terms is exponential in the number of coordinates.
For a fixed configuration this does not matter.
In particular the theorem settles a configuration of eight coordinates and three cuts, placed at the vertices of a cube, in $\poly(T)\,m^4$ operations, where $m$ is the alphabet size and each cut carries at most $T$ products.
The last subsection shows that the exponent is much smaller when the terms use only a few distinct partitions.
This gives a first result for a growing number of coordinates, \cref{src:8.2}.
\cref{sec:src:9} improves the dependence further by counting distinct factor tables in place of terms.

\subsection{Sums of partition products}

We fix the vocabulary, which is that of \cref{sec:src:5.1}.
The coefficient array of a set-multilinear polynomial has one coordinate for each group of variables, and the coordinate takes as many values as the group has variables.
We therefore call the coordinates groups, and we call the set of values of a coordinate its alphabet.

\begin{definition}\label{src:8:def1}
Let $U$ be a finite set of groups, where group $i\in U$ has the alphabet $[a_i]=\{1,\dots,a_i\}$ with $a_i\ge 1$.
A tensor on a subset $B\subseteq U$ is an array $f[u_B]$ with one entry for every index $u_B\in\prod_{i\in B}[a_i]$.
We call $B$ the scope of $f$.
A tensor on the empty set is a scalar.
A table is a tensor that is given by the list of all its entries, so a table with scope $B$ has $\prod_{i\in B}a_i$ entries.

Let $\pi$ be a partition of $U$, and let $f_B$ be a tensor on $B$ for every block $B\in\pi$.
The partition product of these factors is the tensor on $U$ with the entries $\prod_{B\in\pi}f_B[u_B]$, where $u_B$ is the part of the index $u$ that belongs to the groups in $B$.
A mixed-cut sum is a sum of partition products
\[
F[u]=\sum_{a=1}^{N}\ \prod_{B\in\pi_a}f_{a,B}[u_B],
\]
in which the partitions $\pi_1,\dots,\pi_N$ of $U$ may differ from term to term.
The mixed-cut zero test asks whether $F$ is the zero tensor.
When it is not, a witness is an index $u$ with $F[u]\neq 0$.
\end{definition}

The input of a mixed-cut zero test consists of the partitions $\pi_a$ and of the factors $f_{a,B}$, each given as an explicit table.
It is not an oracle for the entries of a dense coefficient vector that is only given implicitly.
We write $N$ for the total number of partition products and $h$ for the maximum cardinality of a block.
The largest table of the input has size
\[
M_0=\max_{B}\ \prod_{i\in B}a_i ,
\]
where $B$ runs over the scopes of the input factors.
The full array $F$ has $\prod_{i\in U}a_i$ entries, which can be far more.
A term may also carry a scalar coefficient.
Such a coefficient can be kept separately or multiplied into one of the factors.

The alphabet sizes $a_i$ are allowed to differ.
This is useful, because two groups that are never separated by a partition of the input can be merged into one group, whose alphabet is the product of the two alphabets.

Two notions recur in the proofs.
A slice of a tensor is obtained by fixing some of its coordinates.
If $f$ is a tensor on $B\cup C$, with $B$ and $C$ disjoint, and $w$ is a tuple of values for the coordinates in $C$, then the slice $f(\,\cdot\,,w)$ is a tensor on $B$.
Pivots for a list of tensors $g_1,\dots,g_r$ on $C$ are tuples $w_1,\dots,w_r$ of values for the coordinates in $C$ such that the evaluation matrix $(g_\ell(w_j))_{j,\ell}$ is invertible.
Pivots exist if and only if the tensors are linearly independent, and they certify the independence with $r$ evaluations of each tensor.

\begin{example}\label{src:8:ex1}
Take four groups $1,2,3,4$, each with the alphabet $[m]$, and let
\[
F[u_1,u_2,u_3,u_4]=\sum_{a=1}^{T}f_a[u_1,u_2]\,g_a[u_3,u_4]+\sum_{b=1}^{T}f'_b[u_1,u_3]\,g'_b[u_2,u_4].
\]
The first sum uses the partition $\{1,2\}\mid\{3,4\}$ and the second uses $\{1,3\}\mid\{2,4\}$.
Neither partition refines the other, and their only common refinement is the partition into four single groups.
Regard $F$ as a matrix whose rows are indexed by $(u_1,u_2)$ and whose columns are indexed by $(u_3,u_4)$.
The first sum is then a matrix of rank at most $T$.
A single product of the second sum can have rank $m^2$.
For instance, let $f'_b[u_1,u_3]$ be $1$ if $u_1=u_3$ and $0$ otherwise, and define $g'_b[u_2,u_4]$ in the same way.
The product is then the identity matrix of size $m^2$.
The same happens with the two partitions exchanged.
Here $N=2T$, $h=2$ and $M_0=m^2$, while the full array has $m^4$ entries.
\end{example}

One configuration with eight groups and three partitions is used as a test case in this section and in \cref{sec:src:9.1}.
Index the groups by the vertices $v=(v_1,v_2,v_3)\in\{0,1\}^3$ of a cube, and give each group the alphabet $[m]$.
For $i\in\{1,2,3\}$ and $b\in\{0,1\}$ let $S_i^b=\{v:v_i=b\}$.
The sets $S_i^0$ and $S_i^1$ are two opposite faces of the cube, and we call the partition $S_i^0\mid S_i^1$ the $i$-th cut.
The input is a sum $X_1+X_2+X_3$, in which $X_i$ is a sum of at most $T$ products of a table on $S_i^0$ and a table on $S_i^1$.
Every table has $m^4$ entries and the full array has $m^8$.
Any two of the three cuts have a common refinement into four edges of the cube, and all three together separate the eight vertices.
It is the smallest configuration in which three cuts are in general position, in the sense that all eight intersections of their sides are nonempty.
A flattening along one of the cuts keeps one of the three summands at rank at most $T$ and gives no bound on the other two, as in \cref{src:8:ex1}.

For the integer version of the problem the entries of the factor tables are integers, and they need not be written out in binary.
We allow each entry to be given by a scalar DAG.
This is a circuit without variables and without division: its leaves are integers written in binary, and its gates add, subtract or multiply.
A scalar DAG with $s$ gates can compute an integer with more than $2^s$ binary digits, for instance by squaring the number $2$ repeatedly.
By the expanded heights of the input we mean the bit lengths of the integers that its scalar DAGs compute.
The algorithms below never write these integers out, and their cost does not depend on the expanded heights.

The quotient is returned as a circuit as well.
A tensor $G$ on $U$ with integer entries is the coefficient array of the set-multilinear polynomial
\[
\sum_{u}G[u]\prod_{i\in U}x_{i,u_i}
\]
in the variables $x_{i,j}$ with $i\in U$ and $j\in[a_i]$.
By a coefficient circuit for $G$ we mean a division-free integer circuit that computes this polynomial.
When all entries of $F$ are divisible by $p$, the coefficientwise quotient $F/p$ is the tensor with the entries $F[u]/p$.

\subsection{The zero test and division by a prime}\label{sec:src:8.1}

The theorem of this subsection says that a mixed-cut sum can be tested for zero at about the cost of reading its largest table, once the number of groups and the number of terms are bounded.
The algorithm works on the explicit factor tables of the input and on tables with smaller scopes that it derives from them.
The full coefficient array is never written, and the bound is in the size $M_0$ of the largest local table and not in the size of the full array.

\begin{headline}
\begin{theorem}\label{src:8.1}
Let $U$ be a set of $q$ coefficient groups, with group $i$ of alphabet size $a_i\ge 1$.
A tensor $F$ is given as a sum of $N$ products over partitions of $U$, with explicit tables for all factors.
Set
\[
M_0=\max\Bigl(1,\ \max_{B}\prod_{i\in B}a_i\Bigr),\qquad X=N+q+2,
\]
where $B$ runs over the scopes of the input factors.
\begin{enumerate}[label=(\roman*)]
\item Over any field there is a deterministic zero test which, on a nonzero input, returns the index of a nonzero coefficient.
Its cost in field operations is at most
\[
M_0\,X^{\exp(O(q))},
\]
with an absolute constant in the exponent.
\item More generally, let the factor entries be supplied as integer scalar DAGs and let $p$ be prime.
The same bound, now counting field operations and operations on newly constructed scalar DAGs, in addition to reading the supplied DAGs and their binary leaves, tests $F=0 \pmod p$.
Modular arithmetic and node addresses incur ordinary polynomial bit overhead in their individual bit lengths, and not in the number of local coefficient entries.
On acceptance the algorithm constructs an ordinary division-free integer circuit for the coefficientwise quotient $F/p$.
No bound on the expanded integer heights is needed.
\item All table scopes used by the construction are subsets of input scopes.
\end{enumerate}
\end{theorem}
\end{headline}

The factor $M_0$ is the size of one table of the input, so an algorithm that reads its input cannot have a smaller exponent on $M_0$.
The factor $X^{\exp(O(q))}$ depends on the number of terms and on the number of groups only.
We call the exponent of this factor the term exponent of the bound.

\begin{example}\label{src:8.1:ex1}
For the cube configuration of the previous subsection we have $q=8$ groups, $N\le 3T$ products and $M_0=m^4$.
The exponent $\exp(O(q))$ is then an absolute constant, and $X\le 3T+10$.
So \cref{src:8.1} decides whether $X_1+X_2+X_3=0$, and returns a witness if not, in $\poly(T)\,m^4$ operations.
Expanding the sum would cost $m^8$.
In the same way the sum of \cref{src:8:ex1} is tested in $\poly(T)\,m^2$ operations.
This settles one finite configuration, and not the problem for a number of groups that grows.
\end{example}

The idea of the proof is to remove the largest blocks first.
Take the sum $F=\sum_af_a\,g_a+\sum_bf'_b\,g'_b$ of \cref{src:8:ex1} and the block $B=\{1,2\}$.
Choose among the tables $g_a$ a basis $g_1,\dots,g_r$ of their span, and choose pivots $w_1,\dots,w_r\in[m]^2$ for this basis, which are values of the coordinates $(u_3,u_4)$.
Writing every $g_a$ in the basis collects the first sum into $\sum_\ell A'_\ell\,g_\ell$, with new tables $A'_\ell$ on $\{1,2\}$.
If $F=0$, then setting $(u_3,u_4)=w_j$ for $j=1,\dots,r$ and inverting the evaluation matrix expresses every $A'_\ell$ as a linear combination of the slices of the second sum at the points $w_j$.
A slice of $f'_b[u_1,u_3]\,g'_b[u_2,u_4]$ at fixed values of $u_3$ and $u_4$ is a product of a table on group $1$ and a table on group $2$.
So the tables on $\{1,2\}$ can be replaced by sums of products on smaller scopes.
Whether this replacement is legitimate is checked on the $m^2$ entries of a table on $\{1,2\}$, and a failed check points to a nonzero coefficient of $F$.

In general the complement of the chosen block carries products over several partitions.
Finding a basis and pivots for them requires zero tests of the same kind on fewer groups, and this is the recursion.
Writing out the replacements multiplies the number of terms.
The order of the operations decides how fast this number grows: all blocks of one size are treated before any replacement is written out.
When only single groups are left, a basis is built one group at a time.
For integer inputs every replacement is exact modulo $p$, and the error divided by $p$ is written down as a circuit at the moment the replacement is made.

\begin{proof}
We describe the algorithm modulo a prime $p$ for integer inputs.
It has two layers.
The first layer works with residues modulo $p$: it decides whether $F$ vanishes modulo $p$ and finds a witness.
The second layer is optional.
It maintains a list of integer circuits, which we call the quotient list, and $F/p$ is assembled from this list at the end.
For a zero test over a field, omit the quotient list and read every equality below in the field.
Scalar coefficients of product terms may be kept separately or incorporated into a local factor.
When there are no groups, $F$ is a scalar and the computation is a scalar computation.
For an integer tensor $A$ we write $\overline{A}$ for its residue modulo $p$.

Step 1: dividing a scalar by $p$.
The entries of the tables are scalar DAGs, and their values may be too long to write down.
We need to divide such a value by $p$ when we know that it is divisible.
For a division-free scalar integer DAG one can construct, node by node, the Euclidean representation
\[
z=p\,q_z+r_z,\qquad 0\le r_z<p,
\]
of the value $z$ of every node.
Here $r_z$ is an explicit integer and $q_z$ is a node of a new scalar DAG, and earlier constructions are kept and shared.
Explicit integer leaves are divided by ordinary Euclidean division.
At an addition or subtraction of values $x,y$ we have $x\pm y=p(q_x\pm q_y)+(r_x\pm r_y)$, so the quotient is
\[
q_x\pm q_y+\floor{(r_x\pm r_y)/p} .
\]
At a product we have $xy=p(p\,q_xq_y+q_xr_y+q_yr_x)+r_xr_y$, so the quotient is
\[
p\,q_xq_y+q_xr_y+q_yr_x+\floor{r_xr_y/p} .
\]
The remainders and the displayed floors are computed explicitly on bounded integers.
This is the scalar form of the carry recurrence of \cref{src:7.2}.
When $r_z=0$ the node $q_z$ computes $z/p$.
Thus whenever a local table is known to be divisible by $p$, we may compile its exact divided table entry by entry.

The replacement factor tables that the algorithm creates below use only ordinary sums and products of entries of previous tables and of explicit integer constants.
They never use a value that was obtained by a division.
We can therefore maintain the Euclidean representation of every new entry as it is created, with a constant number of new circuit nodes for each arithmetic operation.
Divided tables are used only in the quotient list.

Step 2: the terminal case, products of factors on single groups.
Consider a list of $n$ products in which every factor has a single group as its scope.
We give a procedure of polynomial cost that decides whether their sum vanishes modulo $p$, finds a witness if it does not, and computes the quotient if it does.
Number the groups $1,\dots,q$ and let $f_{a,i}$ be the factor of term $a$ on group $i$.
A scalar coefficient of the term is incorporated into the first factor when there is at least one group.
Write
\[
P_{a,k}=\prod_{i=1}^{k}f_{a,i}
\]
for the prefix of term $a$ on the first $k$ groups.
For each $k$ we maintain three things.
Firstly, a basis $B_{1,k},\dots,B_{r_k,k}$ selected from the prefix products $P_{a,k}$: the residues of its members are linearly independent modulo $p$ and span the residues of all $P_{a,k}$.
Secondly, $r_k$ coordinate tuples on the first $k$ groups, called pivots, at which the evaluation matrix of the residues of the basis is invertible.
Thirdly, exact relations
\begin{equation}\label{eq:S13:prefix}
P_{a,k}=\sum_{j=1}^{r_k}c_{aj,k}\,B_{j,k}+p\,D_{a,k}
\end{equation}
for all $a$.
The coefficients $c$ are the canonical integer lifts of their field values, and the $D_{a,k}$ are ordinary circuits.

At $k=0$ all prefix products are $1$.
The basis is the single element $1$, all coefficients are $1$ and all $D_{a,0}$ are $0$, so the assertion is immediate.
The empty list of terms is trivial separately.

Suppose that the basis at $k$ is given.
Multiplying \eqref{eq:S13:prefix} by $f_{a,k+1}$ and reducing modulo $p$ gives
$\overline{P}_{a,k+1}=\sum_jc_{aj,k}\,\overline{B}_{j,k}\,\overline{f}_{a,k+1}$.
So the next prefix products, taken modulo $p$, lie in the tensor product of the span of the basis at $k$ with the coordinate space of group $k+1$.
In the basis of this tensor product formed by the $\overline{B}_{j,k}$ and the coordinate vectors of group $k+1$, the product $\overline{P}_{a,k+1}$ has the entries
\[
c_{aj,k}\,\overline{f}_{a,k+1}(u),\qquad 1\le j\le r_k,\ u\in[a_{k+1}].
\]
These coordinate vectors have length at most $na_{k+1}$.
Gaussian elimination on them selects new independent prefix products, which form the basis at $k+1$, and gives the new coefficients $c_{a\ell,k+1}$.
To obtain pivots, restrict the tensors to the previous pivot tuples times all $a_{k+1}$ values of the new coordinate.
This restriction is injective on the tensor product space, because the evaluation matrix of the basis at $k$ is invertible at the previous pivots.
The restricted new basis is therefore still independent, and row selection finds $r_{k+1}$ of these tuples at which its evaluation matrix is invertible.
Equivalently, one can compute the new basis directly on this restriction.

For the integer relations, let $b_\ell$ be the index of the term that gives the new basis product, $B_{\ell,k+1}=P_{b_\ell,k+1}$.
Consider the local arrays
\[
L_{aj}(u)=c_{aj,k}\,f_{a,k+1}(u)-\sum_{\ell}c_{a\ell,k+1}\,c_{b_\ell j,k}\,f_{b_\ell,k+1}(u)
\]
on group $k+1$.
They vanish modulo $p$: this is the basis relation $\overline{P}_{a,k+1}=\sum_\ell c_{a\ell,k+1}\overline{P}_{b_\ell,k+1}$, written in the coordinates above.
Now multiply \eqref{eq:S13:prefix} for the term $a$ by its next factor $f_{a,k+1}$, and subtract the new basis combination, that is, \eqref{eq:S13:prefix} for each term $b_\ell$ multiplied by $c_{a\ell,k+1}f_{b_\ell,k+1}$.
The result is
\[
P_{a,k+1}-\sum_\ell c_{a\ell,k+1}B_{\ell,k+1}
=\sum_jB_{j,k}\,L_{aj}+p\Bigl(D_{a,k}f_{a,k+1}-\sum_\ell c_{a\ell,k+1}D_{b_\ell,k}f_{b_\ell,k+1}\Bigr).
\]
Hence \eqref{eq:S13:prefix} holds at $k+1$ with
\begin{align*}
D_{a,k+1}={}&\sum_jB_{j,k}\,(L_{aj}/p)+D_{a,k}f_{a,k+1}\\
&-\sum_\ell c_{a\ell,k+1}D_{b_\ell,k}f_{b_\ell,k+1}.
\end{align*}
All divisions here are divisions of the arrays $L_{aj}$, which are local arrays on a single coordinate.
They are compiled by Step~1.
This proves the invariant.

At the final prefix, $k=q$, the sum of the terms is
\[
\sum_aP_{a,q}=\sum_j\Bigl(\sum_ac_{aj,q}\Bigr)B_{j,q}+p\sum_aD_{a,q}.
\]
The residues of the $B_{j,q}$ are independent, so the sum vanishes modulo $p$ if and only if every $\sum_ac_{aj,q}$ vanishes modulo $p$.
If one of these numbers does not vanish, the sum is a nonzero combination of the basis modulo $p$.
Since the evaluation matrix at the stored pivots is invertible, the sum is then nonzero at one of the pivots, and this pivot is a witness.
If all of them vanish, the quotient of the sum by $p$ is
\[
\sum_j\frac{\sum_ac_{aj,q}}{p}\,B_{j,q}+\sum_aD_{a,q}.
\]
There are at most $n$ basis elements at each step, and all linear algebra and table work have cost $M_0(n+q+2)^{O(1)}$.
In particular the terminal step does not enumerate a grid of $n^q$ entries, which is the size that a product of $q$ bases, one for each coordinate space, can have.

Step 3: one scope.
Consider now a current expression $H$ with $n$ product terms.
Choose a scope $B$ of maximal cardinality among its factors, and suppose that its size is $s\ge 2$.
Group the terms that contain the block $B$ as
\[
G_B=\sum_{a=1}^{t}A_aR_a ,
\]
where $A_a$ is the factor on $B$, including a term scalar if present, $R_a$ is the product of the remaining factors, and $t\le n$.
The $R_a$ are partition products on the complement $U\setminus B$.

The complementary products have an independent basis modulo $p$, say $R'_1,\dots,R'_r$, selected from the products $R_a$.
We also need pivot tuples $w_1,\dots,w_r$ on the complement such that the evaluation matrix
\[
Q_{j\ell}=\overline{R}'_\ell(w_j)
\]
is invertible.
The $R_a$ are tensors on $U\setminus B$ and may be much larger than $M_0$, so the basis cannot be found by elimination on tables.
We construct it by incremental row selection, going through the list $R_1,\dots,R_t$.
Suppose that a basis and pivots have been found for the products before $R_a$.
Fit the unique coefficient vector $c_a=(c_{a\ell})_\ell$ at these pivots, that is, the vector with $\sum_\ell c_{a\ell}\overline{R}'_\ell(w_j)=\overline{R}_a(w_j)$ for all $j$.
Then apply the zero test recursively to the complement expression
\[
R_a-\sum_{\ell=1}^{r}c_{a\ell}R'_\ell .
\]
There are at most $t$ terms in any such query, since the $r$ basis products were selected among the products that precede $R_a$.
The recursion is on $q-s$ groups.
If the recursive test returns a witness $w$, the residual vanishes at the old pivots and not at $w$.
In that case we add $R_a$ to the basis and $w$ to the pivots.
The new evaluation matrix is invertible: subtracting the fitted combination from the new evaluation column leaves zeros at the old pivots and a nonzero entry at the new pivot.
If the recursive test accepts, $R_a$ depends on the basis modulo $p$, and we retain the recursively compiled quotient $E_a$ of the displayed residual.
For basis products we use their trivial exact relation, with $E_a=0$.
Coefficient vectors are extended by zeros when later pivots are added.
Using the same letters for the canonical integer lifts of the coefficients, in the integral setting we have
\[
R_a=\sum_\ell c_{a\ell}R'_\ell+p\,E_a .
\]
This construction also covers $r=0$, when all the complements are zero modulo $p$.

Define local tables $A'_\ell=\sum_ac_{a\ell}A_a$ on $B$.
In the field, $G_B=\sum_\ell A'_\ell R'_\ell$, and integrally the discrepancy is $p\sum_aA_aE_a$.
Evaluate $\overline{H}=\overline{G}_B+(\overline{H}-\overline{G}_B)$ at a pivot $w_j$ on the complement.
Since $\overline{G}_B(\,\cdot\,,w_j)=\sum_\ell Q_{j\ell}\overline{A}'_\ell$, multiplying by the inverse of $Q$ gives
\begin{equation}\label{eq:S13:slices}
\sum_j(Q^{-1})_{\ell j}\,\overline{H}(\,\cdot\,,w_j)
=\overline{A}'_\ell+\sum_j(Q^{-1})_{\ell j}\,(\overline{H}-\overline{G}_B)(\,\cdot\,,w_j).
\end{equation}
So if $\overline{H}=0$, the invertible pivot matrix forces
\begin{equation}\label{eq:S13:reconstruct}
\overline{A}'_\ell=-\sum_j(Q^{-1})_{\ell j}\,(\overline{H}-\overline{G}_B)(\,\cdot\,,w_j).
\end{equation}

Every term on the right of \eqref{eq:S13:reconstruct} is a product of factors on proper subsets of $B$.
Indeed, let $C$ be a factor scope in a term that does not contain the block $B$.
Then $C\ne B$, and $C$ cannot strictly contain $B$ because $B$ has maximal cardinality.
Slicing the factor at $w_j$ leaves the scope $C\cap B$, which is therefore a proper subset of $B$.
Empty intersections contribute scalars.
Let $\widetilde{A}_\ell$ be the integral list of partition products on $B$ defined by the right-hand side of \eqref{eq:S13:reconstruct}, using the integer slices and the canonical lifts of the coefficients $-(Q^{-1})_{\ell j}$.
It is a sum of at most $r(n-t)\le n^2$ products.

Evaluate and verify \eqref{eq:S13:reconstruct} on the local table on $B$, of size at most $M_0$.
By \eqref{eq:S13:slices} the difference of the two sides of \eqref{eq:S13:reconstruct} is $\sum_j(Q^{-1})_{\ell j}\overline{H}(\,\cdot\,,w_j)$.
If any check fails, at least one of the $r$ pivot slices $\overline{H}(\,\cdot\,,w_j)$ of the full current $H$ is therefore nonzero: if all of these slices vanished, then inversion of $Q$ would give all the checked identities.
Scanning those slices returns a nonzero coefficient of $\overline{H}$.

If all checks pass, replace the group $G_B$ by $\sum_\ell\widetilde{A}_\ell R'_\ell$.
For now each $\widetilde{A}_\ell$ is treated as one explicit table on $B$, together with its decomposition over smaller scopes.
We call this stored decomposition the annotation of the table.
The number of terms has not increased, since $r\le t$.
The replacement is exact modulo $p$.
Integrally, write $D_\ell=(A'_\ell-\widetilde{A}_\ell)/p$ for the quotient table, which is compiled locally by Step~1.
The exact discrepancy of the replacement, divided by $p$, is
\[
\frac{G_B-\sum_\ell\widetilde{A}_\ell R'_\ell}{p}=\sum_aA_aE_a+\sum_\ell D_\ell R'_\ell .
\]
To see this, substitute $R_a=\sum_\ell c_{a\ell}R'_\ell+pE_a$ into $G_B$, which gives $G_B=\sum_\ell A'_\ell R'_\ell+p\sum_aA_aE_a$, and use $A'_\ell-\widetilde{A}_\ell=pD_\ell$.
Add this circuit to the quotient list.
Wherever two of its factors are multiplied they have disjoint sets of groups, so the quotient is an ordinary set-multilinear integer coefficient circuit.
A local table is converted to such a circuit by listing its at most $M_0$ entries.
Previous entries of the quotient list and previous factor tables are retained with sharing.

Step 4: phases.
Let $s\ge 2$ be the current maximal cardinality of a scope.
Process every scope of cardinality $s$ by Step~3, one after the other, before expanding any of the stored decompositions.
We call this a phase.
The cost bound relies on treating all scopes of one size together, as the count of terms below shows.

We check that Step~3 stays valid during a phase.
No annotation is expanded during the phase, so no scope of the current expression has more than $s$ groups.
All scopes of cardinality $s$ are therefore maximal when they are processed, and the reconstruction argument of Step~3 applies to each of them.
A later scope compression only changes its own factor.
All other factors in its newly selected complement products come from terms of the current expression.
Therefore annotations made for previously processed scopes of this phase remain valid, even when an annotated factor is retained by a new complement basis.
If an annotated factor is sliced in \eqref{eq:S13:reconstruct}, we use its explicit table and not an expansion of its annotation.
Annotations are local to the current phase of the invocation that made them: a new recursive invocation treats the factor tables supplied to it as fresh input without annotations.

Let $n_0$ be the number of terms at the beginning of the phase.
Step~3 does not increase the number of terms, so there are no more than $n_0$ terms anywhere in the phase, and each stored decomposition has at most $n_0^2$ summands.
At the end of the phase expand these annotations simultaneously.
A product term has at most $q/s$ factors of size $s$, so it expands into at most $(n_0^2)^{q/s}$ terms, and the new number of terms is at most
\begin{equation}\label{eq:S13:phase-growth}
n_0^{\,1+2q/s}.
\end{equation}
No block of size $s$ survives, and every newly introduced scope is a proper subset of a removed scope.
Repeat at the new maximal size.
When all scopes are single groups, apply the procedure of Step~2.

Each successful replacement or expansion preserves the tensor modulo $p$, so any witness obtained is a witness for the original input.
Over the integers an expansion is an exact identity, and each replacement changes the expression by $p$ times a circuit that was added to the quotient list.
In the accepting case the last expression is $p$ times the terminal quotient of Step~2.
The discrepancies telescope, and the sum of the quotient list and of the terminal quotient is $F/p$.

Step 5: the cost, including recursive calls.
Fix the original $q,N,X,M_0$ throughout this estimate.
At one processed scope, apart from the recursive calls, all work is bounded by $M_0(n+q+2)^{O(1)}$ for the current number $n$ of terms.
This covers the evaluation of the basis, scalar and local table work, matrix inversion, the extraction of a witness, and the construction of circuits with sharing.
A recursive call is only made to test a complement residual, which has at most $n$ terms and fewer groups.
The number of such calls per scope is at most $n$.
There are at most $2^q$ distinct scopes and at most $q$ phases in any one invocation.
The explicit expansion at the end of a phase is charged to the resulting number of terms.
All descendants use only subscopes of the original scopes, so no table exceeds $M_0$.
This proves part~(iii).

Consider a path from the root to a leaf of the recursion tree.
If a child is called while the parent processes size $s$, the maximum scope size of the child is at most $s$, and the expansion for size $s$ has not yet taken place in the parent.
Thus for each $t=2,\dots,q$, a phase expansion for size $t$ is charged at most once along such a path.
A recursive call does not increase the number of terms, and by \eqref{eq:S13:phase-growth}, used with the original $q$, an expansion for size $t$ raises it at most to the power $1+2q/t$.
Hence every number of terms anywhere on the path is bounded by $X^{P_q}$, where
\[
P_q=\prod_{t=2}^{q}(1+2q/t)\le\binom{3q}{q}\le 2^{3q}.
\]
For the first inequality, $\prod_{t=2}^{q}\frac{t+2q}{t}=\frac{(3q)!}{(2q+1)!\,q!}=\frac{1}{2q+1}\binom{3q}{q}$.

The number of recursive calls made by any invocation is at most $q\,2^q\,X^{P_q}$, and the recursion depth is at most $q$, since a nonterminal call removes at least two groups.
Since $q\le X$ and $2\le X$, the entire recursion tree has at most
\[
\bigl(q\,2^q\,X^{P_q}\bigr)^{q}\le X^{O(qP_q+q^2)}
\]
nodes.
Multiplying by the polynomial work bound per invocation, including all expansions, proves the claimed estimate $M_0X^{\exp(O(q))}$.
The same accounting charges all local scalar DAG nodes and all generated nodes of the quotient circuit.
Sharing prevents any expansion of the integer values.
Residues and explicitly bounded scalar arithmetic can be handled with polynomial bit overhead in the encoding and in $\log p$.
\end{proof}

\subsection{Partition families with few cuts}

The exponent $\exp(O(q))$ of \cref{src:8.1} comes from the growth of the number of terms.
This number is raised to a power at the end of every phase, and there can be one phase for each block size from $q$ down to $2$.
When the products of the input use only $K$ distinct partitions, two changes reduce the exponent.
Firstly, groups that lie in the same block of every partition can be merged, which reduces the number of groups.
Secondly, the phases can be organized by another quantity than the cardinality of a scope, namely by the number of partitions that keep the scope inside one block.
There are then at most $K$ expansions along any branch of the recursion.

\begin{proposition}\label{src:8.1:prop1}
Suppose that the products of the input of \cref{src:8.1} are taken over $K$ supplied partitions of the original groups.
Before applying \cref{src:8.1}, merge all original groups that have identical block membership in every one of the $K$ partitions, and let $q$ be the number of the resulting groups.
Then the tests and the construction of the quotient in \cref{src:8.1} can be carried out within the bound
\begin{equation}\label{eq:S13:few-cuts}
M_0\,(N+q+K+2)^{O(qK+q^2)\,(1+2q)^K},
\end{equation}
with the operations counted as in that theorem.
If each original partition has at most $r$ blocks, then $q\le r^K$, and the exponent in \eqref{eq:S13:few-cuts} is $\exp(O(K^2\log(2r)))$.
\end{proposition}

In a cost estimate one may use either this bound, which is organized by depth, or the bound of \cref{src:8.1}, which is organized by cardinality.

\begin{proof}
We follow the proof of \cref{src:8.1} and say what changes.

Step 1: merging groups.
Two original groups that have identical block membership in every one of the $K$ partitions are never separated by a factor scope.
The classes of such groups are the nonempty cells of the common refinement of the $K$ partitions.
Call these cells the new groups, and let their number be $q$.
A cell is one coordinate whose alphabet is the product of the alphabets of its original groups, so a cell with $b$ original groups of alphabet size $m$ has alphabet size $m^b$.
The factor tables of the input are the same arrays as before, so the largest explicit input factor table size is unchanged.
A cell is determined by the $K$ blocks that contain it, one from each partition.
So if each original partition has at most $r$ blocks, then $q\le r^K$.

Step 2: intersection scopes.
The scopes of the input factors are blocks of the original partitions.
In Step~3 of the proof of \cref{src:8.1} a factor with scope $C$ is sliced to a factor with scope $C\cap B$, and all other factors of the new terms come from terms of the current expression.
So the initial scopes and every scope introduced by slicing or refinement are nonempty intersections of original blocks, considered as unions of cells.
We call such sets intersection scopes.

Step 3: a depth for scopes.
For an intersection scope $B$, define
\[
\delta(B)=\#\{\,j\in[K]:\ B\text{ is contained in a block of the $j$-th original partition}\,\}.
\]
If $C\subsetneq B$ are two intersection scopes, then $\delta(C)>\delta(B)$.
Indeed every partition counted for $B$ is counted for $C$.
Suppose that they were counted by the same partitions, and write $C$ as an intersection of original blocks.
Each of these blocks belongs to a partition that is counted for $C$, hence for $B$.
So $B$ lies in a block of that partition, and this block is the one that contains $C$, because two blocks of one partition that both meet $C$ are equal.
Every original block used to express $C$ as an intersection would therefore contain $B$ as well, which contradicts $C\subsetneq B$.
Moreover a scope containing more than one cell has $\delta(B)<K$, because the cells are the classes of equal membership in all $K$ partitions.

Step 4: phases by depth.
In the preceding algorithm one may thus instead batch, in each phase, all scopes with more than one cell that have the minimum value of $\delta$ in the current expression.
Such scopes are maximal under inclusion: a scope of the current expression that strictly contains one of them would have more than one cell and a smaller value of $\delta$, against the choice of the minimum.
The reconstruction for one scope used the maximal cardinality of $B$ only to exclude a factor scope that strictly contains $B$.
So all the local reconstruction statements continue to apply.
Proper intersections have strictly greater $\delta$, so after the expansion at the end of a phase the minimum has increased.
The argument that annotations stay valid during a phase does not use cardinality.
A product term can contain at most $q$ annotated factors, so the expansion at the end of a phase has the bound $n\mapsto n^{1+2q}$ on the number of terms.

Step 5: the recursion.
In a complement recursion, the remaining scopes are still intersections of original blocks, disjoint from the removed block.
Use the same global $\delta$, defined by the $K$ original partitions, in every recursive invocation.
When a child is called during a phase for depth $s$, the minimum depth of its scopes with more than one cell is at least $s$, and the expansion of the parent for depth $s$ has not yet occurred.
Therefore there are at most $K$ expansion phases charged along an entire path from the root to a leaf, even through recursive calls.
With $Y=N+q+K+2$, every number of terms on such a path is at most $Y^{(1+2q)^K}$.

Step 6: the cost.
The same tree accounting as in Step~5 of the proof of \cref{src:8.1} proves the bound.
An invocation has at most $K$ phases and at most $2^q$ scopes, each scope makes at most as many recursive calls as there are terms, and the recursion depth is at most $q$.
So the recursion tree has at most $\bigl(K\,2^q\,Y^{(1+2q)^K}\bigr)^{q}\le Y^{\,q+q^2+q(1+2q)^K}$ nodes.
Multiplying by the work per invocation, which is $M_0$ times a fixed power of the number of terms, gives \eqref{eq:S13:few-cuts}.

Finally let $q\le r^K$.
Then $(1+2q)^K\le(3r^K)^K=3^K\,r^{K^2}$ and $qK+q^2\le 2K\,r^{2K}$.
Both are $\exp(O(K^2\log(2r)))$, and so is their product.
\end{proof}

The corollary states two regimes in which these bounds give a term exponent that is sublinear in the number of groups, when that number grows.

\begin{corollary}\label{src:8.2}
Suppose the original problem has $d$ groups, each of alphabet size at most $m$, that its products are taken over $K$ supplied partitions, and that every factor involves at most $(1-\epsilon)d$ original groups for a fixed $\epsilon>0$.
The preceding algorithm gives a deterministic zero test that returns a witness and, over a prime modulus, constructive integer division, in time
\[
M_0\,(N+d+K+2)^{o(d)}
\]
in either of the following regimes:
\begin{enumerate}[label=(\roman*)]
\item the common refinement has $q=o(\log d)$ cells, using \cref{src:8.1};
\item the partitions have at most $r$ blocks and $K^2\log(2r)=o(\log d)$, using \eqref{eq:S13:few-cuts}.
\end{enumerate}
Since $M_0\le m^{(1-\epsilon)d}$, these are subdense mixed-cut algorithms on growing degrees.
For binary cuts the second regime is $K=o(\sqrt{\log d})$.
\end{corollary}

Here the degree is the number $d$ of groups, and the dense cost is the size $m^d$ of the full array.
In the bound of the corollary the alphabet size enters only through the factor $M_0\le m^{(1-\epsilon)d}$, and the exponent of the remaining factor is $o(d)$.

\begin{proof}
Every factor involves at most $(1-\epsilon)d$ original groups, each of alphabet size at most $m$, so $M_0\le m^{(1-\epsilon)d}$.
After the merging of \cref{src:8.1:prop1} the number $q$ of groups is at most $d$.
In regime (i), \cref{src:8.1} applied to the merged groups gives the bound $M_0X^{\exp(O(q))}$ with $X=N+q+2\le N+d+K+2$, and $\exp(O(q))=\exp(o(\log d))=d^{o(1)}=o(d)$.
In regime (ii), \cref{src:8.1:prop1} gives the base $N+q+K+2\le N+d+K+2$ and the exponent $\exp(O(K^2\log(2r)))=\exp(o(\log d))=o(d)$.
For binary cuts $r=2$, and $K^2\log 4=o(\log d)$ means $K=o(\sqrt{\log d})$.
\end{proof}

\begin{remark}\label{src:8.1:rem1}
Neither regime of \cref{src:8.2} is asserted for arbitrary partition families coming from circuits.
In particular, the degree splitting of \cref{sec:src:5.3}, applied without restrictions, can generate many distinct cuts.
For a fixed number of cells of the common refinement, \cref{src:8.1} controls the dependence on the alphabet size with the optimal exponent in the input size.
It does not alone furnish a term exponent that is sublinear without restrictions, which is what a general transfer to identity testing in finite characteristic would need.
The growing number of groups is taken up in \cref{sec:src:9} and \cref{sec:src:10}.
\end{remark}

\section{A bound for mixed partitions in the height of the intersection family}
\label{sec:src:9}

In \cref{src:8.1} the cost is governed by the number of product terms.
At the end of each phase the stored decompositions are expanded, and this raises the number of terms to a power.
After several phases the term exponent is exponential in the number of groups.
For $K$ partitions with at most $r$ blocks each it is $\exp(O(K^2\log(2r)))$, by \cref{src:8.1:prop1}.

In this section we count the distinct factor tables instead of the terms.
The input is written with a library of labelled tables, and each product refers to its factors by their labels.
The elimination of \cref{src:8.1} is then carried out on the library.
When a scope is processed, the tables stored under the labels of that scope are changed, and no new label is created on it.
The only new tables are slices of old ones, and their number is bounded by the size of the library and the number of scopes, however many products the input has.
Each time one level of scopes is removed, the library grows from $L$ entries to at most $L+ML^2$, where $M$ is the number of scopes.
The number of levels is the height $H$ of the family of scopes, ordered by inclusion.
This gives \cref{src:9.1}, in which the exponent is $2^H$ times a polynomial in $H$ and in the number of groups that remain after merging.

For $K$ bipartitions the height is at most $K$, and \cref{src:9.2} gives a term exponent $2^{O(K)}$.
It is sublinear in the number $d$ of groups as soon as $K=o(\log d)$, where \cref{src:8.2} required $K=o(\sqrt{\log d})$.

The last two subsections return to a fixed number of groups.
\cref{sec:src:9.1} describes the zero relations between the three cuts of the cube of \cref{src:8.1:ex1}.
\cref{sec:src:9.2} extends the exact division of \cref{src:8.1} from a prime to an arbitrary modulus.

\subsection{Scope systems and factor libraries}

The elimination of \cref{src:8.1} slices tables.
A table with scope $D$, restricted at fixed values of the coordinates outside a scope $B$, becomes a table with scope $D\cap B$.
So the scopes that can appear during the algorithm are nonempty intersections of the scopes of the input.
We take such a family of scopes as the starting point.

\begin{definition}\label{src:9:def1}
Let the underlying coordinate groups be indexed by a finite set.
A scope is a nonempty subset of these groups.
A scope system is a finite family $\mathcal{S}$ of scopes that is closed under nonempty intersections: if $B$ and $C$ are in $\mathcal{S}$ and $B\cap C$ is nonempty, then $B\cap C$ is in $\mathcal{S}$.
We write $M=\abs{\mathcal{S}}$.

Groups that have identical membership in every scope are merged, and the resulting classes are called atoms.
There are $q$ atoms.
Each atom is regarded as one coordinate, whose alphabet is the Cartesian product of the alphabets of its constituent groups.
Every scope is a union of atoms.
We write $a_v$ for the alphabet size of the atom $v$ and set
\[
M_0=\max_{B\in\mathcal{S}}\ \prod_{v\in B}a_v .
\]

A depth function of height $H$ on $\mathcal{S}$ is a map $\delta\colon\mathcal{S}\to\{1,\dots,H\}$ that satisfies
\[
B\subsetneq C\quad\Longrightarrow\quad\delta(B)>\delta(C).
\]
We call $\delta(B)$ the depth of the scope $B$.
\end{definition}

Smaller scopes are deeper.
The number $M_0$ is the size of the largest table whose scope belongs to $\mathcal{S}$.
The scope system and the depth function are regarded as given.
The cost of constructing them is charged separately if needed.

\begin{example}\label{src:9:ex1}
For any scope system one can take $\delta(B)$ to be the length of the longest strict chain of scopes descending to $B$ from a maximal scope, and take $H$ to be the maximum such length.
If $B\subsetneq C$, a chain that descends to $C$ can be prolonged by $B$, so $\delta(B)>\delta(C)$.

For the two partitions of \cref{src:8:ex1}, the nonempty intersections of blocks are the four pairs $\{1,2\}$, $\{3,4\}$, $\{1,3\}$, $\{2,4\}$ and the four single groups.
Here $M=8$, the atoms are the single groups, and $q=4$.
The pairs have depth $1$ and the single groups have depth $2$, so $H=2$.
For the cube of \cref{src:8.1:ex1}, the nonempty intersections of faces are the six faces, the twelve edges and the eight vertices.
Here $M=26$ and $q=8$.
Faces, edges and vertices have the depths $1$, $2$ and $3$, so $H=3$.
\end{example}

The second ingredient is a different way of writing the input.
In \cref{src:8.1} the input was a list of products, and every product carried its own factor tables.
Here the factor tables are collected in a library, and the products refer to them.

For each scope $B\in\mathcal{S}$ the library contains a finite list of tensors on $B$, each given as an explicit table.
Each entry of the list has a label, and we write $L$ for the total number of library entries.
A monomial is a product of library entries whose scopes partition the set $U$ of atoms on which the input lives.
The input is a linear combination of monomials.
A sum of $N$ partition products is of this form when the blocks of its partitions belong to $\mathcal{S}$, with one library entry for each factor of each product.
The labels need not be independent: two labels on the same scope may carry equal tables, or tables that satisfy a linear relation.
The proof uses this freedom.
It changes the table stored under a label and keeps the label and the list of monomials.

The theorem bounds the cost of the zero test by the largest table, times a power of the size of the library and of the number of scopes and atoms.
The exponent is polynomial in the number of atoms and exponential in the height.

\begin{theorem}\label{src:9.1}
Let $\mathcal{S}$ be a scope system with $M$ scopes, $q$ atoms and largest table size $M_0$, and let $\delta$ be a depth function of height $H$, as in \cref{src:9:def1}.
Let $k$ be any field.
For each $B\in\mathcal{S}$, let a library contain a finite list of explicitly tabulated tensors on $B$.
Let $L$ be the total number of library entries.
Suppose a tensor on a union $U$ of atoms is given as a linear combination of monomials, each monomial being a product of library entries whose scopes partition $U$.
After collecting identical monomials, or charging the length of an uncollected input list separately, there is a deterministic algorithm deciding whether this tensor is zero, and returning a nonzero coordinate on rejection, in
\[
M_0\bigl((M+q+2)(L+1)\bigr)^{O((q+1)(q+H+1)2^{H})}
\]
field operations.
The same resource bound, measured in field operations and scalar integer DAG operations, holds for a constructive test modulo a prime $p$: for integer inputs the algorithm either returns a coordinate nonzero modulo $p$ or constructs a division-free integer circuit for the exact quotient by $p$.
\end{theorem}

The proof repeats the elimination of \cref{src:8.1} with two changes.
Firstly, the order is different.
Scopes are processed by depth, starting with the smallest depth, that is, with the largest scopes.
A scope of the smallest depth in use is not strictly contained in another scope in use, and this is what the reconstruction step needs.
All scopes of one depth are processed in one stage, and at the end of the stage their tables are expanded into products over deeper scopes.
After fewer than $H$ stages all scopes in use have depth $H$.
Two different scopes of depth $H$ are disjoint, so all monomials then use one partition, and the test is linear algebra on each block.

Secondly, a replacement acts on the library and not on the list of terms.
In \cref{src:8.1} the terms that contain a block $B$ were replaced by new terms.
Here the monomials stay as they are, and only the tables stored under the labels on $B$ change.
Each is replaced by its image under a linear projection onto the span of the tables that a zero relation forces on $B$.
This does not change the tensor.
The projected tables are combinations of slices of other library entries at the pivots, so they can be expanded over deeper scopes.
A slice of a library entry at a pivot is shared by all monomials that use the entry.
Therefore a stage creates at most $ML^2$ new library entries, and the library grows from $L$ to at most $L+ML^2$ entries.
The base of the cost bound is thus squared from one depth to the next.
This doubles the exponent at each depth and produces the factor $2^H$.

\begin{proof}
Throughout, library labels need not be independent.
Because of this we can change the value at a label without introducing any new labels at its scope.
All products are over disjoint scopes.

Collect identical monomials into one coefficient, using a canonical ordering of their labels.
We call the resulting list of monomials with their coefficients the coefficient list.
With $q'$ atoms in the current subproblem and $L'$ library labels, there are at most $(L'+1)^{O(q')}$ possible monomials, since each has at most $q'$ factors.
We allow arbitrary coefficient lists of this size throughout, and not only a fixed number of terms that are pure products.

The recursive procedure has two parameters: the number $q'$ of atoms in $U$, and a lower bound $\ell$ on the depth of all scopes used in the coefficient list.
Library entries not used in the current coefficient list may be discarded.
For $U=\emptyset$, the tensor is a scalar.
A coefficient list with no nonzero monomials is also immediate.
A recursive call works on its own copy of the library, so the changes that it makes to the values of labels stay inside the call.

Step 1: the terminal case.
If all used scopes have depth $H$, any two distinct such scopes are disjoint.
Indeed, a nonempty intersection of distinct overlapping scopes is in $\mathcal{S}$ and is strictly smaller than at least one of them.
Its depth would be greater than $H$, contradicting the depth bound.
Therefore all monomials use the same partition of $U$: the scopes of one monomial cover $U$, so every used scope meets one of them and is equal to it.
For each block of this partition, row-reduce its library tables to an independent basis.
Expand the coefficient list using these bases, collecting identical monomials.
The products of basis entries are independent.
The tensor is zero if and only if all collected coefficients vanish.
On rejection, choose coordinate pivot sets for the block bases and find a nonzero value on their product grid.
Such a value exists because each basis has an invertible evaluation matrix on its pivot set, so the evaluation of the products of basis entries on the product grid is invertible as well.
This terminal computation takes
\[
M_0\bigl((M+q+2)(L+1)\bigr)^{O(q'+1)}
\]
operations, with $L$ denoting the current library size.

Step 2: a stage at depth $\ell<H$, and the complement of a scope.
We process every used scope $B$ of depth $\ell$, sequentially, without yet expanding any product into smaller scopes.
No such $B$ is strictly contained in another currently used scope: a strict superset would have depth less than $\ell$.
Let the contribution of the monomials containing $B$ be
\begin{equation}\label{eq:S14:GB}
G_B=\sum_{k=1}^{r_B}A_kR_k ,
\end{equation}
where the $A_k$ are the library labels on $B$ and $R_k$ is an expression on $U\setminus B$ given by a coefficient list in the existing library.
It collects, for the monomials that contain the label $A_k$, the coefficient times the product of the remaining labels.
In particular $r_B\le L$.
A complement expression need not be a pure product.
This is why the induction allows arbitrary collected coefficient lists.

Find an independent family $R'_1,\dots,R'_r$ among the $R_k$, together with coordinate pivots $w_1,\dots,w_r$ on $U\setminus B$ making the matrix $(R'_j(w_s))_{s,j}$ invertible.
This is done by incremental basis construction.
Given the current basis and pivots, solve for the coefficients of the next $R_k$ that match its pivot values, and apply the zero test recursively to the residual expression.
A rejecting witness for that residual is a new pivot, and the original $R_k$ is appended as a basis element.
This extends the invertible evaluation matrix, by the Schur complement criterion: if $Q$ is the current matrix, $b$ the column of values of $R_k$ at the old pivots, $c$ the row of values of the basis at the new pivot $w$, and $d=R_k(w)$, then the enlarged matrix is invertible if and only if $d-cQ^{-1}b\ne 0$, and $d-cQ^{-1}b$ is the value of the residual at $w$.
An accepting test certifies the proposed dependence.
There are at most $L$ recursive tests, each on fewer than $q'$ atoms, with the same library restricted to the complement.
The lower depth bound $\ell$ remains valid.
Write the resulting identities as
\begin{equation}\label{eq:S14:identities}
R_k=\sum_{j=1}^{r}c_{kj}R'_j,\qquad G_B=\sum_{j=1}^{r}H_jR'_j,\qquad H_j=\sum_{k}c_{kj}A_k .
\end{equation}
If $r=0$, $G_B$ is zero, and all labels on $B$ may be set to zero.
The following steps are then omitted.

Step 3: the check on the table of $B$.
Write $F_{\neg B}=F-G_B$, and form the explicit tables
\begin{equation}\label{eq:S14:P}
P_j=-\sum_{s=1}^{r}(Q^{-1})_{js}\,F_{\neg B}(\,\cdot\,,w_s),\qquad Q_{sj}=R'_j(w_s).
\end{equation}
By \eqref{eq:S14:identities} we have $G_B(x,w_s)=\sum_jQ_{sj}H_j(x)$ for a coordinate $x$ on $B$, and by \eqref{eq:S14:P} we have $\sum_jQ_{sj}P_j(x)=-F_{\neg B}(x,w_s)$.
Adding the two,
\begin{equation}\label{eq:S14:witness}
\sum_jQ_{sj}\bigl(H_j(x)-P_j(x)\bigr)=F(x,w_s)\qquad\text{for all }s .
\end{equation}
If $F=0$, necessarily $H_j=P_j$ for every $j$, because $Q$ is invertible.
Check each of these equalities on the full table on $B$, of size at most $M_0$.
A failed check at a coordinate $x$ on $B$ yields a rejecting witness: by \eqref{eq:S14:witness} the nonzero vector $(H_j(x)-P_j(x))_j$, multiplied by $Q$, is $(F(x,w_s))_s$.
Thus one of the pivot slices is nonzero at $x$, and evaluation of the current coefficient list finds it.

Step 4: smaller scopes.
Each $P_j$ also has a stored expression in products over proper subscopes of $B$.
For a monomial of $F_{\neg B}$, restricting a factor on $D$ at $w_s$ leaves a factor on $D\cap B$, or a scalar when the intersection is empty.
A nonempty intersection cannot equal $B$.
That would give a currently used strict superset $D$ of $B$, or a monomial containing $B$, and neither occurs in $F_{\neg B}$.
Hence every newly obtained nonempty scope lies in $\mathcal{S}$, is strictly contained in $B$, and has depth greater than $\ell$.

Step 5: the projection.
If all checks pass, let $W_B$ be the span of the tables $H_1,\dots,H_r$.
Compute a linear projection from the span of the current $A_k$ onto $W_B$ fixing $W_B$.
This can be done by ordinary elimination on the explicit tables, irrespective of dependencies among library labels.
Since the checks gave $H_j=P_j$, the tables $P_j$ span $W_B$, and we can write the projected values as
\[
A'_k=\sum_j\alpha_{kj}P_j .
\]
Replace every label $A_k$ on $B$ by its projected value $A'_k$, keeping the same labels and coefficient list.
Store the displayed expression over smaller scopes as an annotation of each projected label.
This operation preserves the tensor.
It applies the projection to the factors on $B$ in $G_B$, and it fixes every $H_j$ in the expansion of $G_B$ displayed in \eqref{eq:S14:identities}: by linearity,
\[
\sum_kA'_kR_k=\sum_j\Bigl(\sum_kc_{kj}A'_k\Bigr)R'_j=\sum_jH_jR'_j=G_B ,
\]
since $\sum_kc_{kj}A'_k$ is the image of $H_j$ under the projection, and the projection fixes $H_j$.
No other monomials change.

Later scopes of depth $\ell$ are processed using the current, already projected library values.
All labels retain their scopes.
In particular the argument that a processed scope is maximal under inclusion continues to hold.
Previously stored annotations remain valid, since later projections only change labels at a different scope.
A slice factor used in an annotation is a new immutable table, not a reference to a label that will subsequently change.

Step 6: the library count.
There are at most $M$ processed scopes.
For each processed $B$ there are at most $L$ pivot coordinates $w_s$.
At each pivot, at most $L$ current library labels need to be sliced, and all monomials using the same label at that pivot share its slice.
Thus the total number of new labels on smaller scopes created during the entire stage is at most $ML^2$.
This count is independent of the number of monomials in the coefficient list.
The old library has at most $L$ labels at every point during the stage.
Only after the stage finishes do we expand all projected labels using their annotations, remove the labels of depth $\ell$, and collect identical monomials.
The next library size satisfies
\[
L_{\mathrm{next}}\le L+ML^2 .
\]
The expansion can be performed by ordinary multiplication and addition of collected coefficient lists.
Every intermediate product is still over disjoint scopes and uses at most $q'$ atoms.
Hence its collected monomial count is at most $(L+ML^2+1)^{O(q')}$.
Naive pairwise multiplication of such lists and aggregation already gives a sufficiently small bound.
All slices, table comparisons, local eliminations, and operations on coefficient lists within this stage, excluding the recursive tests, cost at most
\[
M_0\,\Lambda^{C(q'+1)},\qquad\Lambda=(M+q+2)(L+1),
\]
for an absolute constant $C$.
After expansion every used scope has depth at least $\ell+1$.
The next library parameter satisfies
\[
(M+q+2)(L_{\mathrm{next}}+1)\le\Lambda^2 .
\]
Invoke the recursive procedure with this new library and depth bound.
All transformations preserve the tensor, so a witness returned in this final recursive call is a witness for the input of the stage.
This proves correctness by induction.

Step 7: complexity.
The at most $ML$ complement tests use fewer atoms, with the same depth bound and no larger library parameter.
The final test uses the same number of atoms, a depth bound increased by one, and library parameter at most $\Lambda^2$.
Write the cost of the procedure as $M_0\Lambda^{E}$.
With $t=H-\ell$, the exponent can therefore be bounded by a recurrence
\begin{equation}\label{eq:S14:recurrence}
E(q',t)\le C'(q'+1)+\max\{E(q'-1,t),\ 2E(q',t-1)\},
\end{equation}
with the missing branch omitted at $q'=0$ or $t=0$ and the terminal exponents bounded by $O(q'+1)$.
Here the term $2E(q',t-1)$ comes from $(\Lambda^2)^{E(q',t-1)}=\Lambda^{2E(q',t-1)}$, and the term $C'(q'+1)$ absorbs the work of the stage and the number of recursive tests.
For a sufficiently large absolute $A$ the bound
\[
E(q',t)\le A(q'+1)(q'+t+1)2^{t}
\]
satisfies the recurrence.
Decreasing $q'$ leaves slack at least $A(q'+1)2^t$, because
\[
(q'+1)(q'+t+1)-q'(q'+t)=2q'+t+1\ge q'+1 ,
\]
and twice the bound at $t-1$ leaves the same slack, because $(q'+t+1)-(q'+t)=1$.
This gives the claimed bound on the number of field operations.
All local tables have scope in $\mathcal{S}$, so no table larger than $M_0$ is ever materialized.

Step 8: the exact quotient by a prime.
For clarity, keep every current library value and coefficient as an integer table or scalar arithmetic DAG, while doing the preceding tests and projections on their residues modulo $p$.
Every scalar DAG can be annotated with its canonical residue $r_g$ and a division-free DAG $q_g$ satisfying $g=r_g+p\,q_g$, as in Step~1 of the proof of \cref{src:8.1}.
For addition or subtraction this follows by adding or subtracting the input carries and the small scalar carry of the residues.
For multiplication $g=xy$, use
\[
q_g=\frac{r_xr_y-r_g}{p}+r_xq_y+r_yq_x+p\,q_xq_y .
\]
The first term is an explicitly computable integer constant, not a division gate.
Input integers are similarly annotated.
With shared DAGs this takes a constant number of new scalar gates per original gate.
In particular an entry known to have residue zero has a constructible exact quotient by $p$.

In the construction of the complement basis, for each dependence certified by an accepting test, lift its coefficients $c_{kj}$ to integer representatives $\widehat{c}_{kj}$.
The inductive quotient procedure applied to its residual supplies a division-free circuit $E_k$ for
\[
R_k-\sum_j\widehat{c}_{kj}R'_j=p\,E_k .
\]
Here the $R'_j$ are the integer complement expressions themselves, not entrywise canonical lifts of their residues.
For a basis element take the corresponding exact representation with unit coefficient and zero carry.
The number of recursive calls is unchanged.
Lift the coefficients of the pivot reconstruction $P_j$ to integer representatives and use the integer slices of the current $F_{\neg B}$.
Thus $P_j$ has an exact product annotation over smaller scopes, and
\[
P_j\equiv H_j:=\sum_k\widehat{c}_{kj}A_k \pmod p
\]
by the checked local identities.
Similarly lift $\alpha_{kj}$ and define the new integer label value by the exact annotation $A'_k=\sum_j\widehat{\alpha}_{kj}P_j$.
Its residue is the required projection.

Let $G'_B=\sum_kA'_kR_k$ be the contribution of the monomials containing $B$ after the replacement.
The exact change of the tensor at this step is accounted for by
\[
\frac{G_B-G'_B}{p}=\sum_j\biggl(\frac{\sum_k\widehat{c}_{kj}(A_k-A'_k)}{p}\biggr)R'_j+\sum_k(A_k-A'_k)E_k .
\]
This follows by substituting $R_k=\sum_j\widehat{c}_{kj}R'_j+pE_k$ into $G_B-G'_B=\sum_k(A_k-A'_k)R_k$.
Each divided local table is entrywise divisible by $p$, because the projection fixes $H_j$ modulo $p$.
Its exact quotient is constructed by the scalar carry recurrence.
If $r=0$, use $A'_k=0$ and the recursively constructed $E_k=R_k/p$.
Accumulate the displayed circuits for the quotient of each change, using immutable snapshots of the factor tables and complement expressions.
The resulting invariant is
\[
F_{\mathrm{input}}=F_{\mathrm{current}}+p\,Q_0 ,
\]
where $Q_0$ is the accumulated division-free circuit.
Expanding the stored annotations at the end of a stage is an exact identity over the integers, so it requires no additional carry.
Aggregation of coefficients is likewise exact scalar arithmetic.

At the terminal shared partition, choose library tables whose residues form a basis on each block.
For each original library label $A$ on that block, elimination gives
\[
A=\sum_j\widehat{c}_jA'_j+p\,D ,
\]
where the $A'_j$ are the chosen basis tables and the exact local table $D$ is supplied by scalar carries.
Replacing the factors of each monomial by these lifted linear combinations one at a time accounts for its exact change divided by $p$, by the usual telescoping product identity: if $A_i=A_i^{*}+p\,D_i$ for the factors $A_1,\dots,A_n$ of a monomial, then
\[
\prod_{i=1}^{n}A_i-\prod_{i=1}^{n}A_i^{*}=p\sum_{i=1}^{n}\Bigl(\prod_{i'<i}A_{i'}^{*}\Bigr)D_i\Bigl(\prod_{i'>i}A_{i'}\Bigr).
\]
Expand and collect the resulting products of basis tables.
Their residues are independent.
Thus on acceptance the collected scalar coefficients are all divisible by $p$.
Divide them using the scalar carry recurrence to obtain the quotient of the terminal tensor.
Adding the accumulated quotient of changes constructs the exact quotient of the input.
On rejection the witness found on the grid of pivots remains valid modulo $p$, because every earlier change preserved the residue tensor.
All scalar annotations, telescoping expressions, and quotient circuits are DAGs with sharing, and their construction costs are bounded by the same recurrence, after increasing its absolute constants.
This proves the constructive assertion.
\end{proof}

\subsection{Inputs over few partitions}

We apply \cref{src:9.1} to a mixed-cut sum whose products are taken over few partitions.
The scope system is the one generated by the blocks of the partitions: it consists of all nonempty intersections of blocks.
Its height is at most the number of partitions, and this number is all that enters the exponent.
We begin with bipartitions, which we also call cuts.

\begin{corollary}\label{src:9.2}
Suppose the original $d$ groups each have alphabet size $m$, and the input is a sum of $N$ products over at most $K$ bipartitions whose two sides have cardinalities at most $h$.
There is a deterministic zero test, which returns a witness and modulo a prime constructs the exact quotient as in \cref{src:9.1}, in
\[
m^{h}\,(N+2)^{2^{O(K)}}
\]
operations, in addition to reading the partition descriptions and ordinary bookkeeping polynomial in $d$ and $K$.
In particular if $h\le(1-\varepsilon)d$ and $K=o(\log d)$, its term exponent is $o(d)$.
\end{corollary}

\begin{proof}
Take $\mathcal{S}$ to consist of all nonempty intersections obtained by selecting at most one side from each of the $K$ cuts, selecting at least one side.
This family is closed under nonempty intersections: if two of its members select different sides of some cut their intersection is empty, and otherwise their intersection is obtained from the union of the two selections.
For each cut there are three choices, namely one of its two sides or neither, so $M\le 3^K$.
Each generated scope is a subset of an original side, and therefore $M_0\le m^h$.
Two groups have identical membership in every scope if and only if they lie on the same side of every cut.
So the atoms of the common refinement are indexed by the binary membership vectors of the original groups, and $q\le 2^K$.

For a generated scope $B$, define $\delta(B)$ to be the number of original cuts on which its membership is constant, that is, one of whose sides contains $B$.
This number is at least $1$ and at most $K$.
The scope $B$ is itself the intersection of all the cut sides containing it.
So a proper subset $B\subsetneq C$ among generated scopes must have strictly larger depth: the cuts that are constant for $C$ remain constant on $B$, with the same sides, and equality of the two sets of cuts would force $B=C$.
Hence $\delta$ is a depth function and $H\le K$.
Initially $L\le 2N$, since each product has at most two factors.

Apply \cref{src:9.1}.
The polynomial factors in $M$ and $q$ and the factor $(q+1)(q+H+1)2^H$ in the exponent are all absorbed into $(N+2)^{2^{O(K)}}$.
More explicitly, the base satisfies $(M+q+2)(L+1)\le(3^K+2^K+2)(2N+1)\le(N+2)^{O(K+1)}$, and the exponent factor is at most $(2^K+1)(2^K+K+1)2^K=O(2^{3K})$.
So the exponent is $O((K+1)2^{3K})$ after changing the base to $N+2$.
If $K=o(\log d)$ this is $o(d)$.
The explicit form also permits $K\le(1/3-\eta)\log_2d$ for any fixed $\eta>0$, since then $(K+1)2^{3K}\le(K+1)\,d^{1-3\eta}$.
No restriction on the relative sizes of the nonempty atoms is required.
\end{proof}

\begin{remark}\label{src:9:rem1}
The same construction applies to more general partition families.
For $K$ original partitions with block counts $b_1,\dots,b_K$, the same intersection family has $M\le\prod_i(b_i+1)$ scopes and $q\le\prod_ib_i$ atoms.
The depth counts the partitions that are constant on a scope, and the same proof gives $H\le K$.
The bound depends on the values of $q$, $M$ and $H$ for the intersection family of the given input, and these may be much smaller.
If $b=\max_ib_i\ge 2$ and every original block has at most $h$ groups, the bound simplifies to
\[
m^{h}\,(N+2)^{b^{O(K)}} ,
\]
where one uses that the initial library has at most $Nb$ labels.
The argument relies on the number of distinct library slices, and not on the number of product terms produced by repeated expansion.

The quotient circuit of \cref{src:9.1} is a circuit on the atoms.
It has one variable for each atom and each element of the alphabet of the atom, and such an element is a tuple of values of the original groups in the atom.
For the quotient circuit on the original groups, replace this variable by the product of the original group variables selected by the tuple.
This restores the original set-multilinear types, with ordinary polynomial overhead in $d$ per explicitly used label.
\end{remark}

\subsection{Zero relations between the three cuts of a cube}\label{sec:src:9.1}

\cref{src:8.1:ex1} decides whether three tensors $X_1$, $X_2$, $X_3$ on the cube, each of small rank across its own cut, add up to zero.
In this subsection we describe what such a relation looks like.

A natural guess is that the individual factors of the three tensors have small rank themselves, with a bound that depends on $T$ and not on the alphabet size $m$.
This assertion about individual factors is false, even for three nonzero contributions of rank one; see \cref{src:9.1:rem2} and \cref{src:9.1:ex1}.
Its failure has a structural explanation in the cube configuration.
A zero relation can contain cancellations that take place between two cut types only, and these can carry factors of arbitrary rank.
After removing these cancellations, the remaining relation has bounded local dimension: it lies in a tensor product of subspaces whose dimensions are bounded in terms of $T$.
All constants and exponents below are independent of the alphabet size and of the field.

Write $V_v=k^m$ for the eight vertices $v\in\{0,1\}^3$ of the cube, and write $V_S=\bigotimes_{v\in S}V_v$ for a set $S$ of vertices.
For $i\in\{1,2,3\}$ let $S_i^b=\{v:v_i=b\}$, $b\in\{0,1\}$, as before.
The rank of a tensor across cut $i$ is its rank in $V_{S_i^0}\otimes V_{S_i^1}$, and we write $\rank_{S_i^0\mid S_i^1}$ for it.
So a tensor has rank at most $T$ across cut $i$ if it is a sum of at most $T$ products of a tensor on $S_i^0$ and a tensor on $S_i^1$.
For distinct $i,j$, the common refinement of the cuts $i$ and $j$ is the partition
\[
\mathcal{P}_{ij}=\{\,S_i^b\cap S_j^c:\ b,c\in\{0,1\}\,\}.
\]
Each of its four blocks is an edge of the cube, parallel to the coordinate axis different from $i,j$.
A product over $\mathcal{P}_{ij}$ is thus a product of four matrices, one on each of these edges.

The theorem splits a zero relation into two kinds of pieces.
The tensors $H_{ij}$ are the cancellations between the cuts $i$ and $j$.
The tensors $Y_i$ form the core, in which all three cuts take part.

\begin{theorem}\label{src:9.3}
Over any field $k$, suppose
\[
X_1+X_2+X_3=0,\qquad \rank_{S_i^0\mid S_i^1}(X_i)\le T\quad(i=1,2,3).
\]
Put $R=12\max(1,T)^5$.
There exist tensors $H_{ij}$ for $i\ne j$ and $Y_1,Y_2,Y_3$ such that
\[
H_{ji}=-H_{ij},\qquad X_i=Y_i+\sum_{j\ne i}H_{ij},\qquad Y_1+Y_2+Y_3=0,
\]
with the following properties.
\begin{enumerate}[label=(\roman*)]
\item For each pair $i\ne j$, $H_{ij}$ is a sum of at most $2^{12}R^5$ products over $\mathcal{P}_{ij}$.
In particular it is a cancellation already supported on the common refinement of the two corresponding cuts.
\item There are subspaces $U_v\subseteq V_v$, common to all three $Y_i$, with
\[
\dim U_v\le R^4,\qquad Y_i\in\bigotimes_{v\in\{0,1\}^3}U_v .
\]
\item Each $Y_i$ has rank at most $R$ across cut $i$.
\item Given the three cut decompositions as explicit factor tables, the decomposition can be constructed deterministically in $\poly(T)\,m^4$ field operations, using the zero test with coordinate witnesses of \cref{src:8.1} on a fixed number of groups.
\end{enumerate}
The assertion holds in particular over every prime field.
\end{theorem}

The proof works with products of four matrices, one on each edge of a perfect matching of the cube.
Step~1 rewrites each $X_i$ as a sum of such products, using the relation itself, and each term remembers the index $i$ of the tensor it came from, which we call its color.
A term of color $i$ never uses an edge parallel to axis $i$.
The matrices on the edges may have large rank.
Step~2 treats one edge $e$.
It splits the matrix on $e$ of every term into two parts by a linear projection.
The first parts have rank at most $R^3$, and the terms with the second parts add up to zero by themselves.
So the expression splits into two zero expressions: one in which all matrices on $e$ have small rank, and one, called marked, in which every term contains the edge $e$.
Doing this for the twelve edges gives at most $2^{12}$ zero expressions.
In the one that was never marked, all matrices have small rank, and this gives the subspaces $U_v$ and the tensors $Y_i$.
In a marked one, all terms contain a common edge, parallel to some axis $h$.
The color $h$ is then absent, and the expression is a cancellation between the other two colors.
Step~4 shows that such a cancellation is a short sum of products over the common refinement of the two cuts.

\begin{proof}
Step 1: reduction to colored edge products.
First compress each cut representation to independent factor families
\[
X_i=\sum_{a=1}^{r_i}A_{i,a}(u_{S_i^0})\,B_{i,a}(u_{S_i^1}),\qquad r_i\le T,
\]
where both displayed families are independent.
Zero contributions may be omitted.
Choose $r_i$ coordinate pivots on $S_i^1$ for the $B_{i,a}$, that is, coordinate tuples at which the evaluation matrix of the $B_{i,a}$ is invertible.
Slicing $X_i=-\sum_{j\ne i}X_j$ at these pivots and inverting their evaluation matrix expresses each $A_{i,a}$ as a sum of at most $r_i\sum_{j\ne i}r_j\le 2T^2$ products.
Each such product is a slice of a product $A_{j,b}\,B_{j,b}$ of some $X_j$ with $j\ne i$.
It has two factors, on the two blocks $S_i^0\cap S_j^0$ and $S_i^0\cap S_j^1$.
Those blocks are cube edges.
Slicing on $S_i^0$ likewise gives the same bound for each $B_{i,a}$.

Expand these descriptions in $X_i$.
Each contribution is now a sum of at most $r_i(2T^2)^2\le 4T^5$ products over perfect matchings of cube edges.
Such a product has four matrix factors, on four disjoint edges that cover the eight vertices, and we call it a matching product.
Keep the color $i$ on its terms.
An edge parallel to axis $i$ never occurs in a term of color $i$, because all four edges of a matching product must stay within the two halves of its original cut.
In total there are at most $12T^5\le R$ terms.

For clarity, the rest of the argument applies to any zero expression of at most $R$ such colored matching products.
The color is an annotation only and does not affect the tensor arithmetic.

Step 2: split on an edge while preserving the zero relation.
Consider a zero expression $G$ of at most $R$ matching products, and fix an edge $e=\{v,w\}$.
Let $I_e$ be the set of its terms whose matching contains $e$.
Write their contribution as
\[
G_e=\sum_{a\in I_e}M_a(u_v,u_w)\,N_a(u_{\overline{e}}),\qquad G=G_e+G_{\neg e},
\]
where $M_a\in V_v\otimes V_w$ is the matrix factor on $e$ and $N_a$ is the product of the other three edge factors, a tensor in the coordinates $u_{\overline{e}}$ of the six vertices outside $e$.
We call $N_a$ the context of the term.
An empty $I_e$ requires no operation.

Choose an independent basis $N'_1,\dots,N'_r$ from the $N_a$ and write
\[
N_a=\sum_jc_{aj}N'_j,\qquad G_e=\sum_jM'_jN'_j,\qquad M'_j=\sum_ac_{aj}M_a .
\]
We call the $M'_j$ the effective matrices on $e$.
Choose $r$ coordinate pivots $z_1,\dots,z_r$ on the complement of $e$ for this basis.
Inverting the pivot evaluation matrix in the identity $G_e=-G_{\neg e}$ expresses each $M'_j$ as a linear combination of the $r$ matrix slices $G_{\neg e}(\cdot,\cdot,z_l)$.
Every term of $G_{\neg e}$ has the endpoints of $e$ in two different matching edges.
Upon fixing the other six coordinates it becomes an outer product on $V_v\otimes V_w$: the matrix on the edge at $v$ becomes a vector in $V_v$, the matrix on the edge at $w$ becomes a vector in $V_w$, and the other two matrices become scalars.
It follows that
\begin{equation}\label{eq:S14:edge-rank}
\rank(M'_j)\le r\,\#\{\text{terms of }G_{\neg e}\}\le R^2 .
\end{equation}

Let $W_e$ be the span of the matrices $M_a$, and let $L_e$ be the span of the effective matrices $M'_j$.
Choose a linear projection $P_e\colon W_e\to L_e$ which fixes $L_e$.
This uses only ordinary linear algebra on the explicit matrix tables.
All matrices in $L_e$ have rank at most $rR^2\le R^3$, by \eqref{eq:S14:edge-rank}.

Split the factor $M_a=P_eM_a+(I-P_e)M_a$ in every term containing $e$.
This gives two colored expressions:
\begin{align*}
G_e^{\mathrm{mark}}&=\sum_{a\in I_e}(I-P_e)M_a\,N_a ,\\
G_e^{\mathrm{unmark}}&=G_{\neg e}+\sum_{a\in I_e}P_eM_a\,N_a .
\end{align*}
Both are zero.
Indeed the first is $\sum_j(I-P_e)M'_jN'_j=0$, because $P_e$ fixes every $M'_j$, and their sum is $G$.
The marked expression contains only terms having edge $e$.
In the unmarked one every factor on $e$ has rank at most $R^3$.
Each expression still has at most $R$ terms.
For each color, the terms of that color in the two expressions add up to the terms of that color before the operation.
A zero context basis, $r=0$, is covered by the projection $P_e=0$.

This is a projection onto the space of effective matrices.
It is not a computation of the span of all matrices of low rank in $W_e$, and no algorithm for enumerating or recognizing that latter span is required.

Step 3: iterate over the twelve edges.
Apply the preceding split to every current expression, successively for the twelve cube edges.
The projection is allowed to depend on the expression being split.
Every resulting leaf expression is zero, has at most $R$ terms, and carries a set of marked edges, namely the edges at which it was taken as the marked part.
At most $2^{12}$ leaves occur.
For each color $i$, the original tensor $X_i$ is the sum of the contributions of color $i$ at all leaves.

On the unique unmarked leaf, or the zero expression if it is absent, all edge factors have rank at most $R^3$.
Processing another edge changes only its own matrix factors, so an earlier rank bound is never lost.
For a matrix in $V_v\otimes V_w$, its support space at $v$ is the smallest subspace $U\subseteq V_v$ such that the matrix lies in $U\otimes V_w$, and the dimension of this space is the rank of the matrix.
For each vertex $v$, take $U_v$ to be the span of the support spaces at $v$ of all factors in this leaf.
Every term has one edge incident to $v$, at most $R$ terms occur, and each support space has dimension at most $R^3$.
Hence $\dim U_v\le R^4$.
Denote the contribution of color $i$ in this unmarked leaf by $Y_i$.
It is a sum of at most $R$ matching products that respect cut $i$, so it has rank at most $R$ across cut $i$.
It belongs to $\bigotimes_vU_v$, and $Y_1+Y_2+Y_3=0$ because the leaf is a zero expression.

Now take a marked leaf and choose any one of its marked edges, say an edge parallel to axis $h$.
Every term of this leaf still contains that edge, since later splits can only remove terms or modify their other matrix factors.
Therefore no term has color $h$.
If $\{i,j,h\}=\{1,2,3\}$, its two possible color contributions $Z_i,Z_j$ satisfy $Z_i=-Z_j$.
Each is a sum of at most $R$ matching products respecting its own cut.
Thus $Z_i$ has rank at most $R$ across both cuts $i,j$.
If only one color is present, its contribution is zero and the same statement applies.

Step 4: a rank bound on the common refinement.
We use the following elementary observation about two cuts.
Suppose a tensor $Z$ on four groups $W_{00},W_{01},W_{10},W_{11}$ has rank $r$ across $\{00,01\}\mid\{10,11\}$ and rank $s$ across $\{00,10\}\mid\{01,11\}$.
Then it is a sum of at most $r^3s^2$ products over the four single groups.
To see this, express
\[
Z=\sum_{a=1}^{r}A_a\otimes B_a
\]
with independent factor families for the first cut.
Slice on the last two groups at $r$ coordinate pivots for the $B_a$.
Each slice of $Z$ is a sum of at most $s$ products of a tensor on $W_{00}$ and a tensor on $W_{01}$, by the second decomposition of rank $s$.
Inverting the evaluation matrix shows that each $A_a$, viewed as a matrix on $W_{00}\mid W_{01}$, has rank at most $rs$.
Slice the first two groups analogously to obtain the same bound for every $B_a$ on $W_{10}\mid W_{11}$.
Expanding their matrix rank decompositions gives at most $r(rs)^2=r^3s^2$ products, as claimed.
The zero tensor is immediate.

Apply this observation to the tensor $Z_i$ of a marked leaf, using the four groups $W_{bc}=V_{S_i^b\cap S_j^c}$.
It follows that $Z_i$ is a sum of at most $R^5$ products over $\mathcal{P}_{ij}$.
Choose an orientation of the unordered pair $\{i,j\}$, add $Z_i$ to $H_{ij}$ and $-Z_i$ to $H_{ji}$, and repeat for all marked leaves.
Each split preserves the sum of the terms of each color, and this proves $X_i=Y_i+\sum_{j\ne i}H_{ij}$ and $H_{ji}=-H_{ij}$.
There are at most $2^{12}$ leaves, proving the stated bound on the number of products over the common refinement.

Resource bound.
Step~1 uses only basis computations and explicit slices on factor tables with four groups, and hence costs $\poly(T)\,m^4$ operations.
For a split in Step~2, the contexts $N_a$ are matching products on six groups with matrix factors.
Their independent basis and coordinate pivots can be found by the zero test with witnesses of \cref{src:8.1} on a fixed number of groups, in $\poly(R)\,m^2$ operations.
All subsequent calculations at that split concern explicit matrix tables and likewise take $\poly(R)\,m^2$ operations.
The number of splits is an absolute constant.
Step~4 may form the factors on four groups of the two cut representations of each marked leaf, and thus costs $\poly(R)\,m^4$ operations in total: the rank decompositions on the intersections have rank at most $R^2$, and pivot elimination stopped after that many pivots scans at most a table with $m^4$ entries per pivot.
The local spaces $U_v$ are obtained by matrix basis computations.
Since $R$ is a fixed polynomial in $T$, these costs prove the constructive assertion.
\end{proof}

\begin{remark}\label{src:9.1:rem1}
The construction can also be made into a direct zero test, without assuming acceptance in advance.
Check every factor reconstruction in Step~1 on its explicit table.
A mismatch supplies a nonzero coefficient of the original tensor among its pivot slices.
In Step~2, reject whenever an effective matrix violates \eqref{eq:S14:edge-rank}.
Such a violation certifies that the expression is nonzero, since \eqref{eq:S14:edge-rank} is necessary for a zero expression.
Whether or not the current expression is zero, its marked part is zero by the projection onto the effective matrices.
Consequently its unmarked part equals the current tensor.
The marked branches need not be tested when only a zero decision is requested.
After processing all edges, all factors in the remaining unmarked expression have rank at most $R^3$.
Compute the local spaces $U_v$, choose coordinate pivots for each, and check the tensor on the product grid of the pivots, which has at most $(R^4)^8$ entries.
Since all terms belong to $\bigotimes_vU_v$, this grid decides the identity.
The resource bound remains $\poly(T)\,m^4$.
\end{remark}

\begin{remark}\label{src:9.1:rem2}
The ranks of the individual factors cannot be bounded in terms of $T$ alone.
Step~1 of the proof writes every factor $A_{i,a}$ and $B_{i,a}$ of the cut decompositions as a sum of products of two matrices on edges.
The assertion that such matrices have rank bounded in terms of $T$ is false, even for three nonzero contributions that each have rank one across their own cut, as \cref{src:9.1:ex1} shows.

The proof of \cref{src:9.3} identifies the defect in such a uniform bound on the ranks of the original factors.
A factor of high rank on an edge can survive in a contribution only through a cancellation involving cut types that preserve that edge, that is, cuts with a side that contains the edge.
For the three coordinate cuts of a cube, at most two colors preserve any edge.
The pieces of high rank are therefore removable as cancellations between pairs of cuts, supported on the common refinement of the pair.
Only the core of bounded dimension requires all three colors at once.
\end{remark}

\begin{example}\label{src:9.1:ex1}
Let $m\ge 2$, and let $e_{bc}=\{(b,c,0),(b,c,1)\}$, for $b,c\in\{0,1\}$, be the four edges parallel to the third axis.
Choose a nonzero vector $x_v\in V_v$ for every vertex $v$, and let $W=\bigotimes_vx_v$.
Let
\[
Z=M_{00}\otimes M_{01}\otimes M_{10}\otimes M_{11},
\]
where $M_{bc}$ is a matrix on the edge $e_{bc}$: the matrices $M_{00}$ and $M_{10}$ are identity matrices, and $M_{01}$, $M_{11}$ are the products $x_v\otimes x_w$ of the chosen vectors at the two vertices of their edges.
Put
\[
X_1=Z,\qquad X_2=-Z-W,\qquad X_3=W .
\]
Their sum is zero.
The tensor $X_1$ is the product of $M_{00}\otimes M_{01}$ on the face $S_1^0=e_{00}\cup e_{01}$ and of $M_{10}\otimes M_{11}$ on the face $S_1^1=e_{10}\cup e_{11}$.
The tensor $X_3$ is a product of eight vectors.
The tensor $Z+W$ is the product of $M_{01}\otimes M_{11}$ on the face $S_2^1=e_{01}\cup e_{11}$ and of a tensor on the face $S_2^0=e_{00}\cup e_{10}$, namely the sum of $M_{00}\otimes M_{10}$ and of a product of four vectors.
This sum is nonzero: fixing the two coordinates on $e_{10}$ at equal values leaves the identity matrix plus a matrix of rank at most one, and $m\ge 2$.
So the three contributions are nonzero, each has rank one across its own cut, and $T=1$.
The factor of $X_1$ on the face $S_1^0$ is a product of two matrices on edges, and one of them is the identity matrix, of rank $m$.

In \cref{src:9.3} one can take $H_{12}=Z=-H_{21}$, the other $H_{ij}$ zero, $Y_1=0$, $Y_2=-W$, $Y_3=W$, and $U_v$ spanned by $x_v$.
The identity matrices have moved into the cancellation $H_{12}$ between the first two cuts, and each of these two cuts has a side that contains the edge $e_{00}$.
\end{example}

\subsection{Composite moduli}\label{sec:src:9.2}

\cref{src:8.1} divides by a prime.
Its proof used that the residues modulo $p$ form a field: the complement products have a basis, and the evaluation matrix at the pivots can be inverted.
For a composite modulus neither is available.
The bookkeeping for a prime modulus has a simpler bound, because it can treat the scopes in batches.
Still, the conclusion for a fixed number of groups survives for arbitrary composite moduli.
The proposition below is an extension that does not factor the modulus, and its dependence on $q$ is more conservative.

In this subsection we return to the notation of \cref{src:8.1}.
The letter $M$ now denotes the modulus and $L$ a bound on bit lengths.
The number of scopes and the size of the library of \cref{src:9.1} do not occur.

\begin{proposition}\label{src:9.4}
With the notation of \cref{src:8.1}, let $M\ge 2$ be an arbitrary modulus encoded in binary, and suppose the input factor entries are explicitly given integers of at most $L$ bits.
There is a deterministic zero test modulo $M$ that returns a witness, and on acceptance one can construct an ordinary integer circuit for $F/M$.
The bit cost is at most
\[
M_0\,\bigl(L+\log(2M_0)+1\bigr)^{O(1)}\,\bigl(N+q+\log M+2\bigr)^{\exp(2^{O(q^2)})}.
\]
No factorization of $M$ is required.
During construction, the quotient may also be kept as a list of partition products on subscopes of input factor scopes, with explicit integer local entries.
\end{proposition}

The idea is to replace the basis of the complement products by a module.
For each tuple of coordinates on the complement of a block $B$, the values of the $t$ complement products form a row with $t$ entries in $\Z/M'\Z$, where $M'$ is the current modulus.
These rows generate a module $W$.
Over a field one would choose a basis of the row space.
Over $\Z/M'\Z$ the Smith normal form is the substitute: after a unimodular change of the $t$ terms, $W$ is generated by multiples $d_je_j$ of the unit vectors, with $d_j$ dividing $M'$.
In the new terms the $j$-th complement product is divisible by $d_j$, and the pivots determine $d_j$ times the $j$-th factor on $B$, and no more than that.
The algorithm therefore moves the number $d_j$ from the complement to the block.
It divides the complement product by $d_j$, by a recursive call with the modulus $d_j$, and it replaces $d_j$ times the factor on $B$ by slices on smaller scopes.
To find $W$ the algorithm samples rows.
It certifies that the sample generates all rows by testing the generators of the annihilator of the sample, again recursively.

\begin{proof}
We use the construction for one scope, Step~3 of the proof of \cref{src:8.1}, sequentially and without batching.
We call the processing of one scope a pass.
A recursive invocation removes a nonempty block $B$ of maximal cardinality.
The case with no groups is ordinary scalar division.
Modulus $1$ means that the quotient is the supplied expression itself.
Fix the remaining invocation modulus $M'$, a divisor of the original $M$, and abbreviate $R=\Z/M'\Z$.
We write $H$ for the current expression.
By a quotient list we mean a list of partition products whose sum is the quotient in question.

Step 1: the row module.
For the terms containing $B$, write $G_B=\sum_{a=1}^{t}A_aR_a$ as before.
Let $W\subseteq R^t$ be the row module generated by all evaluation rows
\[
r(w)=(R_1(w),\dots,R_t(w))
\]
on complementary coordinate tuples $w$.
We construct $W$ from sampled rows.
Given the sampled row module $W_0$, compute a generating set for its annihilator under the ordinary coordinate pairing,
\[
W_0^{\perp}=\Bigl\{c\in R^t:\ \sum_ac_ax_a=0\ \text{for all }x\in W_0\Bigr\}.
\]
This is elementary linear algebra with the Smith normal form.
Take integer lifts of the sampled rows, append the rows of $M'I_t$, and put their integer row lattice into Smith normal form by a unimodular column transformation.
The transformed row module is diagonal, with generators $d_je_j$.
Here $d_j\mid M'$, because the lattice contains $M'\Z^t$.
Its annihilator is generated by the vectors $(M'/d_j)e_j$.
Transforming back gives generators for $W_0^{\perp}$.
These calculations, including the coefficients of the change of basis and of the row representations, use integer Smith or Hermite form arithmetic in polynomial bit time.
It is sufficient to reduce the modular coefficients of the row representations modulo $M'$.

For every annihilator generator $c$, recursively test the complement expression $\sum_ac_aR_a$ modulo $M'$.
If one is nonzero, append its witnessed row to $W_0$.
This is a strict enlargement of the module: the row at the witness has a nonzero pairing with $c$, and every element of $W_0$ pairs to zero with $c$.
Otherwise all rows annihilate $W_0^{\perp}$, hence belong to $W_0$: the double annihilator identity $(W_0^{\perp})^{\perp}=W_0$ holds by the displayed diagonal form.
The process terminates after at most $t\log_2M'$ strict enlargements, because each strict enlargement at least doubles the cardinality of the finite module, and $\abs{R^t}=(M')^t$.

Step 2: normalizing the complement.
Retain an integer unimodular column matrix $V$ giving
\[
WV=\bigoplus_{j=1}^{t}d_jRe_j .
\]
Define, over the integers, $R'_j=\sum_aV_{aj}R_a$ and $A'_j=(V^{-1}A)_j$, where $A$ is the column of the tables $A_1,\dots,A_t$.
Then $G_B=\sum_jA'_jR'_j$ holds over the integers.
Every coefficient of $R'_j$ is divisible by $d_j$ over the integers, since its residue modulo $M'$ lies in $d_jR$ and $d_j$ divides $M'$.
Recursively compile an exact quotient list $U_j=R'_j/d_j$ on the complement, using the modulus $d_j$.
Every such list is on subscopes of the complementary input scopes.
The case $d_j=1$ needs no recursive division.

Step 3: the local identity and the replacement.
For each $j$, choose coefficients $\lambda_{js}\in R$ expressing $d_je_j$ as a linear combination of the transformed sampled rows $r(w_s)V$.
Since $G_B(\,\cdot\,,w_s)=\sum_iA'_i\,(r(w_s)V)_i$, we get $\sum_s\lambda_{js}G_B(\,\cdot\,,w_s)=d_jA'_j$ modulo $M'$.
So if $H=0 \pmod{M'}$, the necessary local identity is
\begin{equation}\label{eq:S14:composite-identity}
d_jA'_j=-\sum_s\lambda_{js}\,(H-G_B)(\,\cdot\,,w_s) \pmod{M'}.
\end{equation}
In this formula, the right-hand side is a list $\widetilde{D}_j$ of products on proper subsets of $B$, with explicit integer coefficient lifts and integer factor slices.
When $d_j=M'$ the row generator on the left is zero, and one may take $\lambda_{js}=0$, thus $\widetilde{D}_j=0$.
Verify the displayed identities on the local tables.
The difference of the two sides of \eqref{eq:S14:composite-identity} is $\sum_s\lambda_{js}H(\,\cdot\,,w_s)$ modulo $M'$.
So if one identity fails, not all sampled slices of the full $H$ vanish, and a witnessed nonzero coefficient is obtained by scanning them.
If all pass, replace $G_B$ by the expanded list of partition products $\sum_j\widetilde{D}_jU_j$.
The exact divided discrepancy equals
\[
\frac{G_B-\sum_j\widetilde{D}_jU_j}{M'}=\sum_j\biggl(\frac{d_jA'_j-\widetilde{D}_j}{M'}\biggr)U_j ,
\]
because $G_B=\sum_jA'_jR'_j=\sum_jd_jA'_jU_j$.
The displayed divisions are entrywise exact local divisions on $B$.
Keep this last expression as a quotient list, using the local divided tables as factors, and accumulate such lists.
Their sum over the passes of the invocation is its quotient.
This construction normalizes the complement tensors, and not the right-hand sides on the smaller scopes.
No division of a sum on $B$ is needed as part of the replacement list.

Step 4: termination.
If $B$ is a singleton of maximal cardinality, every term contains $B$ and the right-hand side on smaller scopes is zero, so a successful replacement removes the entire modular expression.
In every other successful pass all replacement scopes in $B$ are proper subsets, and the normalized complement quotient lists introduce only subscopes of existing complementary scopes.
A scope that has been processed does not come back: when $B$ is processed no scope has more groups than $B$, and every later scope is a subset of a scope that was present and different from $B$.
Thus processing one scope of maximum cardinality at a time takes at most $2^q$ passes in an invocation.
The input group count strictly decreases in all recursive complement calls.
This proves termination and correctness of the induction on quotient lists.
Witnesses and modular identities are retained under every replacement.

Step 5: the lengths of the lists.
For the quantitative bound, list lengths do not depend on $M_0$.
In a pass with $n$ current terms, the number of sampled rows and the number of annihilator tests are polynomial in $n+\log M+q$.
Every such query and every complementary normalization has at most $n$ terms and fewer groups.
If $P(q-1)$ bounds the exponent for the length of the output quotient list on smaller group sets, then the lengths of the expanded replacement and correction lists are bounded by
\[
(n+\log M+q+2)^{P(q-1)+O(1)} .
\]
Indeed there are at most $n$ normalized lists, and each is multiplied by at most a polynomial number of local product terms.
Local divided tables count as single factors.
As there are at most $2^q$ sequential passes, the exponent for list lengths and for scalar arithmetic and recursive work may be bounded by a recurrence
\[
E(q)\le\bigl(C+E(q-1)\bigr)^{C2^{q}}
\]
with an absolute $C$ chosen large enough to absorb the polynomial work on row modules and on the accumulated quotient.
Its solution is $E(q)=\exp(2^{O(q^2)})$: the logarithm of $E$ is multiplied by at most a constant times $2^q$ when $q$ increases by one, and $\prod_{i\le q}2^{i}=2^{q(q+1)/2}$.
Every explicit table scope is contained in an original scope, so the charged table factor is at most $M_0$.

Step 6: the heights.
The expanded scalar heights also stay bounded in the stated resource.
If local entries have at most $b$ bits before a pass, then forming the local linear combinations and reconstruction arrays, and exact local divisions, changes the maximum length to at most a polynomial in $n+q+\log M+2$ times $b+1$.
Indeed the Smith form calculation uses sampled residues and integers of polynomial bit length in $n+\log M+q$, independent of $M_0$ and $b$.
Each evaluated product has at most $q$ local factors, each local linear combination has at most a polynomial number of summands, and exact division by a positive integer cannot increase the absolute value.
The complementary normalization lists have the bound on bit lengths for fewer groups, with input bit length at most the aforementioned polynomial times $b+1$.
All normalizations in the same pass use only current input tables, so their height factors are not multiplied by their number.
The maximum height after at most $2^q$ sequential passes is consequently bounded by
\[
(L+1)\,\bigl(N+q+\log M+2\bigr)^{\exp(2^{O(q^2)})},
\]
by the same type of recurrence, enlarging its absolute constant if necessary.
Thus bounded exact integer arithmetic, modular reduction, and exact local divisions give the displayed bit complexity, with no dependence on the size of an expanded full tensor.
Finally compile each quotient list of partition products into the ordinary coefficient circuit by listing local table entries and multiplying on disjoint types, sharing repeated factors.
\end{proof}

\section{Mixed-cut zero testing at growing degree}
\label{sec:src:10}

The tests of \cref{sec:src:8,sec:src:9} decide whether a sum of partition products is zero.
Their cost is the size of the largest factor table times a power of the number of terms, and the exponent of that power grows with the number of groups, or with the number of cuts from which the partitions are built.
In \cref{src:8.1} the exponent is $\exp(O(q))$ for $q$ groups, which is a constant only when the number of groups is fixed.
The statements obtained so far for a growing number of groups, \cref{src:8.2,src:9.2}, require that the supplied partitions have a very small common refinement or come from very few cuts.
In this section the number $d$ of groups and the number $N$ of terms grow together, and the partitions are arbitrary.

We recall the input.
There are $d$ groups, each with alphabet $[m]$.
A coordinate is a tuple $u=(u_1,\dots,u_d)\in[m]^d$, and for a set $B$ of groups we write $u_B$ for the part of $u$ on $B$.
Take a partition $\pi$ of the $d$ groups into blocks and, for each block $B\in\pi$, a table $f_B$ with $m^{\abs{B}}$ entries.
The array with entries $\prod_{B\in\pi}f_B[u_B]$ is called a partition product, and the block $B$ is called the scope of the factor $f_B$.
The input is a sum $F$ of $N$ partition products, whose partitions may all be different.
We call $d$ the degree, because $F$ is the coefficient array of a set-multilinear polynomial of degree $d$, with one set of $m$ variables for each group.

Listing all $m^d$ coefficients of $F$ decides whether $F=0$.
The aim is to save a constant fraction of the exponent of $m$, and to pay for the number of terms no more than a factor $(N+2)^{o(d)}$.
We call the exponent of $N+2$ in a running time the term exponent.
A term exponent that is sublinear in $d$, with no restriction on the partitions, is what a general transfer from identity testing in finite characteristic would need, as was said after \cref{src:8.2}.
By a zero test with witness we mean a procedure that decides whether $F=0$ and, when $F\neq0$, returns a coordinate $u$ of the original input with $F[u]\neq0$.

\begin{definition}\label{src:10.1}
Fix a prime $p$ and a constant $0<\eta<1$, and put $\F=\F_p$.
On $d$ groups of alphabet $m$, an input of admissible mixed-cut zero testing is a sum
\[
F[u]=\sum_{a=1}^{N}\ \prod_{B\in\pi_a} f_{a,B}[u_B],\qquad \abs{B}\le h\le(1-\eta)d ,
\]
in which every $f_{a,B}$ is an explicit factor table over $\F$.
We write MCZ for this problem.
The uniform target is a deterministic zero test with witness of cost
\[
(N+2)^{o(d)}\,\poly(d,\log(2m))\,m^{(1-\epsilon)d}
\]
for a fixed $\epsilon>0$ depending at most on $p$ and $\eta$.
When the input consists of $K$ cut types with $T$ products per type one may take $N=KT$; reading the supplied descriptions of the cuts is charged in addition.
\end{definition}

The scope bound $\abs{B}\le(1-\eta)d$ is essential.
A single factor whose scope is all $d$ groups is a table with $m^d$ entries, so without a scope bound one factor can contain the entire input array.

The test of \cref{src:8.1} for a fixed number of groups settles, in particular, the cube configuration of \cref{sec:src:8}: eight groups at the vertices of a cube, with the three cuts of the cube into opposite faces and $T$ products per cut.
It decides this configuration in $\poly(T)\,m^4$ operations, and \cref{src:9.3} describes the identities that can occur.
That resolves one finite configuration.
It does not address \cref{src:10.1}, where the degree is unbounded.

Progress comes from three sources, and they differ in logical status.
Firstly, there are uniform methods: elimination, combined with explicit rank condensers when the geometry of the cuts is favourable.
The condensers are built in \cref{sec:src:10.3} and applied in \cref{sec:src:10.4}, and further uniform regimes are treated in \cref{sec:src:10.5,sec:src:10.6,sec:src:10.7}.
Secondly, there is an existence theorem for universal probes: a short advice string can be reused at every alphabet, and it can be generated uniformly, but at a cost that is exponential in a power of $N$.
This is \cref{sec:src:10.1}.
Thirdly, the uniform problem that remains is reduced to the construction, in polynomial time, of a universal family of binary rank-one probes at logarithmic degree.
This is \cref{sec:src:10.2}.
A uniform algorithm, an algorithm with reusable advice, a uniform algorithm with an expensive preprocessing step, and a reduction to an open construction problem are four different things.
The difference matters for any consequence that passes from an algorithm to a lower bound, so each statement below says which of the four it is.

Most algorithms of this section work by contraction.
Let $E$ be a finite extension of $\F_p$ and let $G$ be a set of groups of alphabet $b$.
A rank-one probe on $G$ is a choice of one vector $\lambda_g\in E^b$ for each $g\in G$.
The contraction of a tensor $T$ on $G$ with the probe is the scalar
\[
\sum_{u\in[b]^G} T[u]\prod_{g\in G}\lambda_g[u_g],
\]
which is the value on $T$ of the linear functional $\bigotimes_{g\in G}\lambda_g$, a functional of rank one.
If $T$ is a partition product $\prod_Bf_B$, the sum factorizes: the contraction of $T$ is the product, over the blocks $B$, of the contractions of the factors $f_B$ with the vectors of the groups in $B$.
So a sum of $N$ partition products is contracted factor by factor, at a cost governed by the largest factor table, and the array of all coefficients is never written down.
We say that a family of probes hits $T$ if some probe of the family has nonzero contraction with $T$.
A family is a hitting family for a class of tensors if it hits every nonzero tensor of the class.
A hitting family for a class that contains the input decides whether the input is zero.
We also contract only some of the groups, and the result is then a tensor on the remaining groups.

\Cref{tab:S15a:regimes} lists further conditions on the scopes under which zero tests with witness are available.
The table only names the regimes.
Their exact hypotheses and their proofs are in \cref{sec:app:PF,sec:app:PG,sec:app:PH}, at the places indicated in the table.
They complement the results at fixed scope and at growing degree that are proved in this section.
In every regime of the table an accepting answer is a statement about the coefficient tensor itself, and a rejecting answer comes with a nonzero coefficient as witness.

{\small\setlength{\LTcapwidth}{\textwidth}
\begin{longtable}{@{}>{\raggedright\arraybackslash}p{0.31\textwidth}>{\raggedright\arraybackslash}p{0.65\textwidth}@{}}
\caption{Further structural regimes for mixed-cut zero testing, with the places where they are stated in full and proved.}
\label{tab:S15a:regimes}\\
\toprule
Scope condition & Method and distinguishing feature\\
\midrule
\endfirsthead
\toprule
Scope condition & Method and distinguishing feature\\
\midrule
\endhead
Small or compatible block cuts, including bounded Hamming neighborhoods
& Common prefix rank, propagation of pivots taken from the input, and exact quotient by the prime; the method uses a compatible order, and not only a bound on the ordinary output rank (\cref{app:PH1:compatible})\\
\addlinespace
Arbitrary blocks of fixed size
& Uniform algorithms for small mass with a fixed saving, for which see also \cref{sec:src:10.6}; the original prefix method separately covers size at most seven, with the exponent stated in \cref{app:PF:fixed-size}\\
\addlinespace
Disjoint, laminar or guarded local compression scopes
& Commuting coefficient projections; cumulative deficits, conditioned overlap, and constructive saturation for composite moduli, with the exponent in the number of scopes that is stated in \cref{app:PH2:scopes}\\
\addlinespace
One or several induced exceptional cuts
& Complementary interpolation using pivot columns of the input and stored slices, followed by a terminal test for small mass (\cref{app:PH2:exceptional})\\
\addlinespace
Growing large scopes with bounded intersections or selective small mass
& Relative scope contraction and fragmentation of shared DAGs (\cref{sec:app:PG}); the weighted version of \cref{sec:src:10.7} permits large unprocessed intersections\\
\bottomrule
\end{longtable}
}

The main positive results below give concrete sublinear term exponents on their stated regimes.
What remains open is the case of arbitrary admissible scopes and arbitrary term counts at all alphabets.

\subsection{Reusable probes and a uniform regime with few terms}
\label{sec:src:10.1}\label{sec:src:10.1.1}

The first result puts no restriction on the partitions.
A counting argument shows that sums of few partition products with bounded scopes have small hitting families of rank-one probes.
Such a family is not given to us, so we treat it as advice: a string that the algorithm receives for free and that depends only on a few parameters of the input.
The earlier version of this result, \cref{app:PF:advice}, uses separate advice for each pair $(d,h)$, of a length that is exponential in the degree.
Here we show that families for chunks of $O(\log N)$ groups over an alphabet of bounded size are enough for every degree and every alphabet.
The list of these families depends only on $N$, $p$ and $\eta$, it has polynomial length, and it can be found by exhaustive search in time exponential in a power of $N$.
The result is therefore an algorithm with reusable advice.
It becomes a uniform algorithm with a fixed saving when the search is affordable, which happens when $N$ is at most a small power of $d$ or when the alphabet is very large.

Fix a prime $p$ and a rational constant $0<\eta<1$.
Throughout this subsection
\[
F=\sum_{a=1}^{N}\ \prod_{B\in\pi_a} f_{a,B},\qquad \abs{B}\le h\le(1-\eta)d ,
\]
is an input on $d$ groups of common alphabet $m\ge2$, with explicitly supplied factor tables over $\F_p$.
The partitions $\pi_a$ may all be different.
A zero test must return a nonzero coefficient of the original input if it rejects.

The theorem says that polynomially many bits of advice, the same for all degrees and all alphabets, give a fixed saving in the exponent of the alphabet at a cost polynomial in $N$.

\begin{headline}
\begin{theorem}\label{src:10.1:thm1}
There exist constants $C,\epsilon>0$ depending only on $p$ and $\eta$, where one may take $\epsilon=\eta/2$, with the following properties.
\begin{enumerate}[label=(\roman*)]
\item For all $d$ and $N$, a deterministic zero test with witness that uses reusable advice of length $(N+2)^C$ bits has time
\[
\poly_{p,\eta}(N,d,\log(2m))\,m^{(1-\epsilon)d}.
\]
\item The advice depends only on $N$, $p$ and $\eta$, and not on $d$, $h$, $m$ or the supplied partitions.
\item After increasing $C$ if necessary, the advice can be generated uniformly and deterministically in time $2^{(N+2)^C}$.
Thus the main time bound of (i) plus this additive cost is the running time of a uniform algorithm, which needs no advice.
\item In the range $d\ge C'\log_2(N+2)$, for a suitable constant $C'$, the stronger saving $3\eta/4$ holds.
\end{enumerate}
\end{theorem}
\end{headline}

The first corollary gives the uniform regime with few terms.

\begin{corollary}\label{src:10.1:cor1}
There is a fixed $\gamma=\gamma(p,\eta)>0$ with the following properties.
\begin{enumerate}[label=(\roman*)]
\item The promise $N\le d^{\gamma}$ gives a uniform deterministic zero test with witness, for all sufficiently large $d$ and arbitrary $m$.
It has the fixed saving in the exponent of the alphabet of \cref{src:10.1:thm1}, and its dependence on $N$ is polynomial, so that its term exponent is a constant.
\item More generally, the additive cost in \cref{src:10.1:thm1} is absorbed whenever $\log_2 m\ge 8(N+2)^C/(\eta d)$, with no lower bound on $d$ in terms of $N$.
\end{enumerate}
\end{corollary}

Part (i) imposes no restriction on the number of cut types or on the way they cross, beyond the number of terms itself.
In particular it permits a polynomial number of completely different, arbitrary balanced bipartitions.
It is not a theorem about few cuts, such as \cref{src:9.2} with its hypothesis $K=o(\log d)$.
Part (ii) weakens the requirement on very large alphabets in the earlier version of the result, \cref{app:PF:advice}, whose preprocessing included a term exponential in the degree.

The second corollary covers every number of terms when the alphabet is small, by falling back on dense enumeration when the number of terms is large.

\begin{corollary}\label{src:10.1:cor2}
Fix any explicit nonnegative function $g$ with $g(d)\to0$.
On the promise $2\le m\le d^{g(d)}$, MCZ for arbitrary $N$ and arbitrary admissible partitions has a uniform deterministic zero test with witness in time
\[
(N+2)^{O_{p,\eta}(1)+O_{p,\eta}(d\,g(d))}\,\poly_{p,\eta}(d,\log(2m))\,m^{(1-\epsilon)d},
\]
with fixed $\epsilon>0$.
The term exponent is $o(d)$.
\end{corollary}

With \cref{src:10.1:cor1} as the test for few terms, this fallback between dense enumeration and a test for few terms covers a substantially wider range of alphabets than it does with only the earlier tests for logarithmically many cuts.
The corollary still excludes the important general regime $N,m=d^{\Theta(1)}$ beyond the threshold on the number of terms in \cref{src:10.1:cor1}.
It says nothing about an unrestricted transfer from circuits to lower bounds.

Here is the idea of the proof of \cref{src:10.1:thm1} when $d$ is large compared with $\log N$.
We cut the $d$ groups into chunks of $s=O(\log N)$ groups, in such a way that every block of every supplied partition meets every chunk in about its fair share of groups.
Restricted to one chunk, each term is then a partition product whose scopes have at most about $(h/d)s\le(1-\eta)s$ groups.
Sums of $N$ such products on $s$ groups form a class small enough for a counting argument.
If $b$ is the alphabet, the class has a hitting family of about $b^{(h/d)s}$ probes, far fewer than the $b^s$ coordinates of the chunk.
We contract the chunks one after the other and branch over the probes of the family.
Each chunk multiplies the number of branches by the size of the family, and it shrinks the largest factor tables by nearly the same factor, so the total work stays close to the size of the largest factor table.
Two points make the families reusable.
The chunk size does not depend on $d$, so neither does the family.
A large alphabet is written in binary digits, and the digits are contracted one level at a time, so only alphabets of bounded size occur.

\subsubsection{Balanced chunks}
\label{sec:src:10.1.2}

We need chunks in which no block of a supplied partition is overrepresented.
A random chunk of size $s$ has this property for one block with high probability, by a tail bound for sampling without replacement.
Two union bounds must be avoided.
A partition can have as many as $d$ blocks, and there are about $d/s$ chunks.
A union bound over the blocks or over the chunks would force $s$ to grow like $\log d$, and the probe families would then depend on the degree.
The following lemma needs only $s$ of order $\log N$.
We call a block of one of the supplied partitions an input block.

\begin{lemma}\label{src:10.1:lem1}
Write $U=[d]$.
Let $0<\alpha<1/4$ be a fixed rational number, and put $\rho=\alpha$ and $\beta=\alpha^2/4$.
There is a constant $c_\alpha$ such that the following holds for $N$ supplied partitions of $U$.
If $s\ge c_\alpha\log_2(N+2)$ and $s\le\alpha d$, we can deterministically find disjoint chunks $P_1,\dots,P_j\subseteq U$ of size $s$ and a remaining set $R$ satisfying
\begin{equation}\label{eq:S15a:chunk-balance}
\rho d\le\abs{R}<\rho d+s\le2\alpha d,
\qquad
\Bigl\lvert\,\abs{B\cap P_i}-\frac{\abs{B}s}{d}\Bigr\rvert\le\alpha s
\quad\text{for every input block $B$ and every $i$.}
\end{equation}
The algorithm takes polynomially many bit operations in $N$ and $d$ for fixed $\alpha$.
\end{lemma}

The proof chooses the chunks one at a time.
For a random choice of one chunk the expected number of blocks that are badly represented is less than one.
The random choice is then replaced by a deterministic one, and the block fractions are followed from one chunk to the next.

\begin{proof}
The chunks are cut out one after the other from the set of groups that are still unused.

Consider one stage.
Let $U'$ be the current set of unused groups, of size $r$, and let $P$ be a uniformly random subset of $U'$ of size $s$.
For an input block $B$ let $\theta_B=\abs{B\cap U'}/r$ and $X_B=\abs{B\cap P}$.
We say that $B$ fails if $\abs{X_B-s\theta_B}>\beta s$.
For every partition $\pi_a$ the fractions of its blocks satisfy $\sum_{B\in\pi_a}\theta_B=1$, even if some blocks have become empty.

The variable $X=X_B$ is hypergeometric with fraction $\theta=\theta_B$: it counts how many of $b=r\theta$ marked elements fall into a random sample of size $s$ from $r$ elements.
We claim that the deviation in either direction satisfies
\begin{equation}\label{eq:S15a:tails}
\Pr[X-s\theta>\beta s]\le e^{-2\beta^2s},
\qquad
\Pr[X-s\theta<-\beta s]\le e^{-2\beta^2s}.
\end{equation}
For $t\ge0$ we have $\mathbb{E}(1+t)^X=\sum_k t^k\,\mathbb{E}\binom{X}{k}$.
The number $\binom{X}{k}$ counts the sets of $k$ sampled elements that are all marked.
Draw the sample as a sequence without repetition.
Each of the $\binom{s}{k}$ sets of $k$ positions receives only marked elements with probability $(b)_k/(r)_k$, where $(x)_k=x(x-1)\cdots(x-k+1)$.
Since $(b-i)/(r-i)\le b/r$ for $0\le i<k$, the coefficient of $t^k$ is
\[
\binom{s}{k}\frac{(b)_k}{(r)_k}\le\binom{s}{k}\theta^k ,
\qquad\text{and so}\qquad
\mathbb{E}(1+t)^X\le(1+\theta t)^s .
\]
Set $1+t=e^{\lambda}$ with $\lambda\ge0$.
The right side is the moment generating function of a sum of $s$ independent Bernoulli variables of mean $\theta$.
The function $\psi(\lambda)=\log(1-\theta+\theta e^{\lambda})-\lambda\theta$ has $\psi(0)=\psi'(0)=0$, and its second derivative is the variance of a Bernoulli variable, which is at most $1/4$.
Hence $\psi(\lambda)\le\lambda^2/8$ and
\[
\mathbb{E}\,e^{\lambda(X-s\theta)}\le e^{s\lambda^2/8}.
\]
By the exponential Markov bound, $\Pr[X-s\theta>\beta s]\le e^{s\lambda^2/8-\lambda\beta s}$, and the choice $\lambda=4\beta$ gives $e^{-2\beta^2s}$.
For the lower tail we apply the same argument to $s-X$, which counts the unmarked elements of the sample and has fraction $1-\theta$.
This proves \eqref{eq:S15a:tails}.

There may be many blocks in one partition, and we do not take a union bound over their number.
Split the blocks of one partition at $\theta_0=\beta/16$.
There are at most $16/\beta$ blocks with $\theta_B\ge\theta_0$, because the fractions sum to one.
By \eqref{eq:S15a:tails} they contribute at most $(32/\beta)e^{-2\beta^2s}$ to the sum of the failure probabilities.
For a block with $\theta_B<\theta_0$ the lower deviation is impossible, since $s\theta_B-X_B\le s\theta_B<\beta s$.
Put $t_0=\lceil\beta s\rceil$.
An upper failure of such a block means $X_B>s\theta_B+\beta s\ge\beta s$, and hence $X_B\ge t_0$.
If $X_B\ge t_0$, some set of $t_0$ sampled positions receives only elements of $B$.
A union bound over these sets of positions gives
\[
\Pr[X_B\ge t_0]\le\binom{s}{t_0}\theta_B^{t_0}\le(e/\beta)^{t_0}\theta_B^{t_0},
\]
where the second step uses $\binom{s}{t_0}\le(es/t_0)^{t_0}$ and $t_0\ge\beta s$.
Since $\theta_B^{t_0}\le(\beta/16)^{t_0-1}\theta_B$ for these blocks, summing over all small blocks of one partition gives at most
\[
(e/\beta)^{t_0}(\beta/16)^{t_0-1}\sum_{B}\theta_B\le(16/\beta)\,4^{-t_0}.
\]
This bound includes arbitrarily many tiny blocks.
The expected total number of failures over all supplied partitions is therefore at most
\begin{equation}\label{eq:S15a:failures}
N\Bigl[(32/\beta)e^{-2\beta^2s}+(16/\beta)4^{-\beta s}\Bigr]<1 ,
\end{equation}
where the inequality holds for $s\ge c_\alpha\log_2(N+2)$ once $c_\alpha$ is large enough in terms of $\beta=\alpha^2/4$.
The inequality has no factor $d$ and no factor for the number of stages.

The random choice is replaced by a deterministic one through conditional expectations.
We decide for one unused group after the other whether it enters the chunk.
At any moment some groups are included, some are excluded, and the others are undecided.
We maintain the conditional distribution of the sample: it consists of the included groups together with a uniformly random subset of the undecided groups, of the size that is still required.
The failure interval of each block stays the one that was fixed at the beginning of the stage.
The conditional failure probability of a block is a hypergeometric tail.
It is determined by the number of undecided groups in the block, the total number of undecided groups, the number of groups of the block that are already included, and the remaining sample size.
If there are $r'$ undecided groups, $b'$ of them in the block, $s'$ still to select, and $f$ groups of the block already included, the probability is
\[
\binom{r'}{s'}^{-1}\sum_{k\,:\ f+k\text{ outside the allowed interval}}\binom{b'}{k}\binom{r'-b'}{s'-k}.
\]
The conditional expected number of failures is the sum of these probabilities over all input blocks.
For the next undecided group we choose inclusion or exclusion, among the feasible choices, whichever has the smaller conditional expectation.
The current expectation is the average of the two, weighted by the conditional probabilities of inclusion and exclusion, so the expectation never increases.
At the end the expectation equals the number of failing blocks, which is an integer, and it is less than one by \eqref{eq:S15a:failures}.
So no block fails.
All binomial coefficients have $O(d)$ bits, the sum for one decision is taken over a common denominator, and there are at most $Nd$ input blocks.
The stage therefore takes polynomial bit time, and it does not enumerate the subsets of size $s$.

We apply this procedure repeatedly, as long as $r-s\ge\rho d$.
Since $s\le\alpha d$ and $\rho=\alpha<1/4$, this happens at least once.
The fraction of a block changes from stage to stage.
If it is $\theta=b/r$ before a chunk is removed, the new fraction is $\theta'=(b-X_B)/(r-s)$, and
\[
\abs{\theta'-\theta}=\frac{\abs{s\theta-X_B}}{r-s}\le\frac{\beta s}{r-s}\le\frac{\beta s}{\rho d}.
\]
After a total of $u$ removed groups, every fraction differs from its original value $\abs{B}/d$ by at most $\beta u/(\rho d)\le\beta/\rho=\alpha/4$.
The chunk chosen at a stage satisfies $\abs{X_B/s-\theta_B}\le\beta$ with the fraction $\theta_B$ of that stage.
So the fraction of each chunk that lies in $B$ is within $\beta+\alpha/4<\alpha$ of $\abs{B}/d$, which is the second part of \eqref{eq:S15a:chunk-balance}.
The procedure stops when $r-s<\rho d$.
The last chunk was removed while $r-s\ge\rho d$, so the remaining set has at least $\rho d$ and fewer than $\rho d+s$ groups, and $\rho d+s\le2\alpha d$.
This proves \eqref{eq:S15a:chunk-balance}.
The bound \eqref{eq:S15a:failures} applies at each stage whatever deterministic choices were made before.
No independence between the stages and no union bound over the stages is used.
\end{proof}

\subsubsection{Probe families for small chunks}
\label{sec:src:10.1.3}

On a single chunk we need a hitting family for sums of at most $N$ partition products whose scopes have at most $k$ groups.
A counting argument provides one with about $b^k$ probes, where $b$ is the alphabet, and a greedy search finds it.
The search is exhaustive.
It is the only expensive step of the whole algorithm, and it is carried out once for each $N$.

\begin{lemma}\label{src:10.1:lem2}
Let $N,s\ge1$, $b\ge2$ and $0\le k\le s$ be integers, and let $E$ be a finite field with $Q\ge2s$ elements.
Consider the tensors on $s$ groups of alphabet $b$ that are sums of at most $N$ partition products with all scopes of size at most $k$ and all factor entries in $E$.
This class has a hitting family of at most $Ab^k$ rank-one probes over $E$, where one may take
\[
A=\bigl\lceil C_1\bigl(Ns\log_2(2Q)+Ns\log_2(2s)+1\bigr)\bigr\rceil
\]
with an absolute constant $C_1$.
The family is found by a deterministic exhaustive search in time polynomial in $s^{Ns}Q^{Nsb^k}\cdot Q^{sb}$.
The search uses no oracle for MCZ.
\end{lemma}

\begin{proof}
A representation is a list of $N$ partitions of the $s$ groups, with blocks of size at most $k$, together with a table over $E$ for each block of each partition.
A sum of fewer than $N$ products is completed by zero products.
A partition of $s$ groups is described by a map from the groups to block labels in $[s]$, so there are at most $s^{Ns}$ lists of partitions.
Each partition has at most $s$ blocks and each table has at most $b^k$ entries.
So there are at most $s^{Ns}Q^{Nsb^k}$ representations over all of $E$.
Several representations may give the same tensor, and this does not matter.

Fix a nonzero tensor $T$ on the $s$ groups.
Its contraction with a probe $(\lambda_g)_g$ is a polynomial of degree $s$ in the $sb$ entries of the probe.
It is not the zero polynomial, because its coefficients are the entries of $T$.
By the elementary bound on the roots of a polynomial of degree $s$, a probe whose entries are independent and uniform in $E$ fails to hit $T$ with probability at most $s/Q\le1/2$.
Consequently, for every finite list of nonzero tensors, some probe hits at least half of the list.

The greedy construction enumerates the representations and their dense tensors and discards those that are zero.
It enumerates all $Q^{sb}$ rank-one probes.
It then repeatedly takes a probe that hits the largest number of the remaining representations, and removes the representations that this probe hits.
Each round removes at least half of what remains, so after at most
\[
1+\log_2\bigl(s^{Ns}Q^{Nsb^k}\bigr)=1+Ns\log_2s+Nsb^k\log_2Q\le b^k\bigl(Ns\log_2(2Q)+Ns\log_2(2s)+1\bigr)
\]
rounds nothing remains.
The chosen probes form a hitting family of at most $Ab^k$ probes, already with $C_1=1$.
The construction is deterministic.
A dense tensor has $b^s\le Q^{sb}$ entries, so the cost is polynomial in the number of representations times the number of probes.
\end{proof}

We fix the parameters for the proof of \cref{src:10.1:thm1}.
Take $\alpha=\eta/128$ in \cref{src:10.1:lem1}.
Choose $s=\lceil C_0\log_2(N+2)\rceil$ with a large fixed constant $C_0=C_0(p,\eta)$, large enough for \eqref{eq:S15a:failures} and for the inequality \eqref{eq:S15a:logA} below.
Fix the threshold integer $m_*=\lceil2^{16/\eta}\rceil$.
We work over a common finite extension $E$ of $\F_p$, whose size $Q$ is the least power of $p$ that is at least $2s$.
The extension can be generated by trial division of monic polynomials, at a cost polynomial in $s$ for fixed $p$.
For each integer $b$ in $[2,m_*]$ and each $0\le k\le s$ let $\Lambda_{b,k}$ be the hitting family of \cref{src:10.1:lem2} for $s$ groups of alphabet $b$, at most $N$ terms and scopes of size at most $k$.
The case of empty scopes concerns scalars only, and any $k$ that is never used may be omitted.
The advice is the list of the families $\Lambda_{b,k}$.

Choose $C_0$ large enough that
\begin{equation}\label{eq:S15a:logA}
\log_2A\le\alpha s\qquad\text{for all }N\ge1 .
\end{equation}
This is possible because $Q=O_p(s)$ and $\log A=O_p(\log(N+2)+\log(s+2))$, while $s$ is a large constant times $\log_2(N+2)$.
Since $b\le m_*$ is bounded independently of $N$, the factor $b^s$ is polynomial in $N$.
A family has at most $Ab^s$ probes, a probe has $sb$ entries, and an entry has $O_p(\log s)$ bits.
So the lengths of all families and their storage are polynomial in $N$.
By \cref{src:10.1:lem2}, all costs of enumeration and greedy selection are at most $2^{(N+2)^C}$ for a suitable fixed $C$.
Explicitly, the logarithm of the number of representations is $O(Nsb^s\log(2Q)+Ns\log(2s))$, and the logarithm of the number of probes is $O(sb\log Q)$.
This is the only exponential preprocessing.
The list of families has no dependence on $d$ or $m$.
It contains the family for every small $b$ and every $k$, so it can be reused at any degree and with any admissible scope bound, for the same $N$, $p$ and $\eta$.

\subsubsection{The contraction schedule}
\label{sec:src:10.1.4}

It remains to say in which order the probes are applied, and to count the work.
The families $\Lambda_{b,k}$ exist only for alphabets $b\le m_*$, so a larger alphabet is first written in binary digits.

For $m\le m_*$ we use one digit of base $b=m$, so that $L=1$ and $M=m=b^L$.
For $m>m_*$ we pad the original alphabet to $M=2^L$ with $L=\lceil\log_2m\rceil$, and use base $b=2$.
Every factor entry that involves an invalid original label is set to zero.
The padded tensor is zero if and only if the original one is zero, and a nonzero coefficient of the padded tensor must have valid labels.
In both cases a label in $[M]$ is written by its $L$ digits in base $b$.
A group then consists of $L$ digit coordinates of alphabet $b$, a factor table on a block $B$ is a table on the $L\abs{B}$ digit coordinates of the groups of $B$, and the tensor has $dL$ digit coordinates.
We write $(g,\ell)$ for the digit coordinate of group $g$ at digit level $\ell$.
All arithmetic from now on is in $E$.

Two elementary facts about contractions are used throughout the section, and we state them once.
The first says that rank-one contraction keeps the form of the input and that a hitting family for slices decides zero.

\begin{lemma}\label{src:10.1:lem3}
Let $T$ be a set of digit coordinates and let $G=\sum_{a=1}^{N}\prod_{B\in\pi_a}g_{a,B}$ be a tensor over $E$ on $T$, where each $g_{a,B}$ is a table on the coordinates of $T$ that belong to groups of $B$.
Let $S\subseteq T$.
\begin{enumerate}[label=(\roman*)]
\item For a rank-one probe $\lambda=(\lambda_c)_{c\in S}$, the contraction of $G$ with $\lambda$ on $S$ is the tensor $\sum_{a}\prod_{B\in\pi_a}g'_{a,B}$ on $T\setminus S$, where $g'_{a,B}$ is the contraction of $g_{a,B}$ with the vectors $\lambda_c$ at the coordinates $c\in S$ that belong to groups of $B$.
\item Let $\Lambda$ be a family of rank-one probes on $S$ that hits every nonzero tensor on $S$ obtained from $G$ by fixing the values of the coordinates in $T\setminus S$.
Then $G=0$ if and only if the contraction of $G$ with every probe of $\Lambda$ is zero.
\end{enumerate}
\end{lemma}

\begin{proof}
For (i), every coordinate belongs to one group, and every group lies in exactly one block of $\pi_a$.
So each coordinate of $S$ occurs in exactly one factor of the product $\prod_Bg_{a,B}$, and the sum over the values of the coordinates in $S$, weighted by the entries of the probe, factorizes over the blocks.
For (ii), suppose $G\neq0$.
Then there is a setting $y$ of the coordinates in $T\setminus S$ at which the slice $G_y$ of $G$ on $S$ is nonzero.
Some probe $\lambda\in\Lambda$ hits $G_y$, and the contraction of $G_y$ with $\lambda$ is the entry at $y$ of the contraction of $G$ with $\lambda$.
So that contraction is nonzero.
The converse is clear.
\end{proof}

The second fact turns a nonzero contraction on all coordinates into a nonzero coefficient.

\begin{lemma}\label{src:10.1:lem4}
Let $G$ be a tensor over $E$ on a set $T$ of coordinates of alphabet $b$, and let $\lambda=(\lambda_c)_{c\in T}$ be a rank-one probe on $T$ whose contraction with $G$ is nonzero.
Then a tuple $x\in[b]^T$ with $G[x]\neq0$ is found by computing at most $b\abs{T}$ contractions of $G$ with rank-one probes on $T$.
\end{lemma}

\begin{proof}
We replace the vectors $\lambda_c$ by standard coordinate vectors, one coordinate at a time, and keep the contraction nonzero.
Suppose some vectors have been replaced, the contraction is still nonzero, and $c$ is the next coordinate.
The contraction is linear in the vector at $c$, and $\lambda_c=\sum_{y\in[b]}\lambda_c[y]\,e_y$.
So the current contraction is the combination, with coefficients $\lambda_c[y]$, of the $b$ contractions in which $\lambda_c$ is replaced by $e_y$.
One of these is nonzero.
We compute the $b$ candidates and keep a nonzero one.
When all vectors are standard coordinate vectors $e_{x_c}$, the contraction is the entry $G[x]$.
\end{proof}

When $G$ is given by factor tables, each contraction in \cref{src:10.1:lem4} is computed factor by factor as in \cref{src:10.1:lem3}, at a cost of the size of the largest factor table times a polynomial in the number of factors and coordinates.

\begin{proof}[Proof of \cref{src:10.1:thm1} for $d\ge C'\log_2(N+2)$]
Enlarge $C'$ so that $s\le\alpha d$ in this range.
Construct the chunks $P_1,\dots,P_j$ and the leftover set $R$ of \cref{src:10.1:lem1} for the supplied partitions on the original groups.
Put
\begin{equation}\label{eq:S15a:scope-k}
k=\min\bigl(s,\lfloor(h/d+\alpha)s\rfloor\bigr).
\end{equation}

The algorithm builds a tree of residual tensors.
The root is the padded input.
A node is a tensor on the digit coordinates that are not yet contracted.
It is stored as $N$ partition products with the original partitions $\pi_a$, and its factor with index $(a,B)$ is a table over $E$ on the remaining digit coordinates of the groups of $B$.
The digit levels $\ell=1,\dots,L$ are processed in order.
At each level the chunks $P_1,\dots,P_j$ are contracted in order, and then the groups of $R$ are processed one at a time.
To contract the chunk $P_i$ at level $\ell$, every current node receives one child for each probe of $\Lambda_{b,k}$.
The child is the contraction of the node with this probe on the coordinates $(g,\ell)$, $g\in P_i$.
So a probe on one chunk contracts the current digit in every original group of the chunk and leaves all other digits uncontracted.
For a group $g\in R$ we branch on the current digit coordinate: every current node receives $b$ children, its slices at the $b$ values of $(g,\ell)$.
After level $L$ every node is a scalar, and the algorithm evaluates these scalars.
It accepts if all of them are zero.

Because the probes are rank one across the original groups of the chunk, \cref{src:10.1:lem3}(i) shows that each individual original factor can be contracted independently on each branch.
The child has the same original partitions and the same number of terms, with fewer digit coordinates.
No tensor on the full set of groups is materialized.

We check that a node is zero if and only if all its children are zero.
For the slices along a leftover coordinate this is clear.
Consider a chunk $P_i$ at level $\ell$, and fix a setting of all remaining digits other than $(g,\ell)$, $g\in P_i$.
The restricted tensor on the chunk is a tensor on $s$ coordinates of alphabet $b$.
It has a representation by at most $N$ partition products over the intersections $B\cap P_i$ of the chunk with the original scopes.
Empty intersections give scalar factors, which are absorbed.
By \eqref{eq:S15a:chunk-balance} each intersection has size at most $(h/d+\alpha)s$, hence at most $k$.
So $\Lambda_{b,k}$ hits every nonzero restricted tensor, and \cref{src:10.1:lem3}(ii) applies.
If the parent residual is nonzero, at least one probe gives a nonzero child residual, and if the parent is zero, every child is zero.
The same argument applies after arbitrary previous contractions, because the hitting families are universal over $E$, and not only over $\F_p$.
By induction the padded input is zero if and only if every leaf is zero.

Here is the time bound, including the scans of parent tables that are needed to form new children.
We write exponents in base $b$.
By \eqref{eq:S15a:logA} each chunk has branching factor at most $Ab^k\le b^{(h/d+2\alpha)s}$.
Put $r=\abs{R}\le2\alpha d$.
The chunks contain $d-r$ groups and each leftover group has branching factor $b$, so each completed digit level contributes to the logarithm of the number of branches at most
\begin{equation}\label{eq:S15a:level-branch}
(h/d+2\alpha)(d-r)+r\le h+4\alpha d .
\end{equation}
Consider the moment after $\ell$ completed digit levels at which the whole chunks already processed on the next level contain $u$ groups.
The number of current branches is at most $b^{\ell(h+4\alpha d)+(h/d+2\alpha)u}$.
By \eqref{eq:S15a:chunk-balance} every processed chunk contains at least $\abs{B}s/d-\alpha s$ groups of an original block $B$, so $B$ has lost at least $\abs{B}u/d-\alpha u$ of its coordinates at the current level.
Thus every factor of a current branch has at most
\[
b^{(L-\ell)\abs{B}-\abs{B}u/d+\alpha u}\le b^{(L-\ell)h-hu/d+\alpha u}
\]
entries.
The upper bound uses $\abs{B}\le h$ and $L-\ell-u/d\ge0$.
To form all children for a new chunk we contract every factor of every parent with every probe by direct summation.
The cost is the number of parent branches, times the new branching factor, times this parent table size, times an overhead polynomial in $N$, $d$ and $L$.
Adding the three exponents gives $Lh+4\alpha\ell d+3\alpha u+(h/d+2\alpha)s$, so the logarithm of the cost is bounded by
\begin{equation}\label{eq:S15a:chunk-cost}
Lh+4\alpha\ell d+3\alpha u+2s\le L(h+6\alpha d),
\end{equation}
using $u\le d$, $s\le\alpha d$ and $\ell\le L-1$.
For the leftover groups we bound the parent table sizes by their sizes at the end of the whole chunks of this level, where $u=d-r$, and we ignore the additional shrinking while we branch on leftover coordinates.
The extra logarithm of the number of branches at any stage of the leftover processing is at most $r$, new children included.
The corresponding bound is
\begin{equation}\label{eq:S15a:leftover-cost}
Lh+4\alpha\ell d+3\alpha(d-r)+r\le L(h+6\alpha d),
\end{equation}
which uses $r\le2\alpha d$ and $\ell\le L-1$.

There are at most $Ld$ stages.
Since $b^L=M$, the sum over the stages, together with reading and padding the input, the scans of the advice, and the arithmetic at the stages, costs
\[
\poly_{p,\eta}(N,d,\log(2m))\,M^{h+6\alpha d}.
\]
All arithmetic in the extension has bit overhead polynomial in $\log Q=O_p(\log s)$, and the indices of the branches have bit lengths polynomial in $d$, $L$ and $\log(N+2)$.
The term exponent is not multiplied by the number of stages, because the stages enter only through the counts of branches already charged in \eqref{eq:S15a:logA}--\eqref{eq:S15a:leftover-cost}.

In the unpadded case $M=m$ and $h+6\alpha d\le(1-\eta+6\eta/128)d$.
In the padded case $M<2m$, and $2^d\le m^{\eta d/16}$ because $m>m_*$.
As $h+6\alpha d\le d$, the loss from padding is at most this factor $2^d$.
Both bounds are thus at most the claimed $m^{(1-3\eta/4)d}$, with additional slack.

For a witness we keep one nonzero leaf and the sequence of rank-one directions on the path to it.
Together they form a rank-one probe on all $dL$ digit coordinates whose contraction with the padded input is nonzero.
By \cref{src:10.1:lem4} we replace these directions by digit coordinate vectors, one digit of one group at a time, and always retain a nonzero full contraction.
At most $b$ candidate values per replacement suffice, and each is computed by contracting the original explicit factors independently.
This adds only an overhead polynomial in $N$, $d$ and $L$ times $M^h$.
The final coefficient is nonzero in the padded tensor, so it has valid labels and is a nonzero coefficient of the original input over $\F_p$.
This proves parts (i), (ii) and (iv) for $d\ge C'\log_2(N+2)$, with the advice consisting of the families $\Lambda_{b,k}$.
\end{proof}

For small degrees a chunk of size $s$ does not fit into the $d$ groups.
This range is covered by an earlier form of the theorem, in which the advice depends on the pair $(d,h)$ and has a length that is exponential in the degree.
It is stated and proved in \cref{app:PF:advice}.

\begin{proof}[Proof of \cref{src:10.1:thm1} for $d<C'\log_2(N+2)$, and conclusion]
For each pair $(d,h)$ with $h\le(1-\eta)d$, \cref{app:PF:advice} provides advice of length $2^{O_\eta(d)}(N+d+2)^{O_{p,\eta}(1)}$, with uniform generation cost
\[
2^{\,2^{O_\eta(d)}(N+d+2)^{O_{p,\eta}(1)}} .
\]
Since $d<C'\log_2(N+2)$, these two quantities are polynomial in $N$ and exponential in a polynomial in $N$, respectively.
We generate and store these advice families for all positive integers $d$ below the threshold and all $h\le(1-\eta)d$.
There are only $O_{p,\eta}(\log^2(N+2))$ such pairs of parameters.
They are stored in addition to the families for small chunks, which do not depend on the degree.
The entire list depends only on $N$, $p$ and $\eta$, and its total generation cost and its storage still have the forms claimed in (i) and (iii).
With this advice, \cref{app:PF:advice} gives the main time bound with saving $\eta/2$ for sufficiently large $d$.
The bounded smaller $d$ are covered by the test of \cref{src:8.1} for a fixed number of groups, which costs $m^h(N+d+2)^{\exp(O(d))}$ and whose term exponent is then a fixed constant.
Scanning even the whole combined advice list adds only time polynomial in $N$.
This covers all remaining degrees.
Together with the first part of the proof it gives the theorem with $\epsilon=\eta/2$.
\end{proof}

\begin{proof}[Proof of \cref{src:10.1:cor1}]
Take for example $\gamma=1/(2C)$.
If $N\le d^{\gamma}$ then $(N+2)^C\le(3d^{\gamma})^C=3^Cd^{1/2}$, so the logarithm of the preprocessing cost is $O(d^{1/2})$.
The main bound is at least $2^{(1-\epsilon)d}$, so for sufficiently large $d$ the preprocessing is absorbed in it.
For such $d$ we also have $d\ge C'\log_2(N+2)$, that is $s\le\alpha d$, so the input falls in the range of \cref{src:10.1:thm1}(iv) and only the families for small chunks are needed.
This proves (i).
For (ii), the hypothesis $\log_2m\ge8(N+2)^C/(\eta d)$ gives $2^{(N+2)^C}\le m^{\eta d/8}$, which is at most the main bound for every $d$.
\end{proof}

\begin{proof}[Proof of \cref{src:10.1:cor2}]
Let $\gamma$ be the constant of \cref{src:10.1:cor1}.
When $N\le d^{\gamma}$ we use \cref{src:10.1:cor1}, whose term exponent is a constant.
It applies for sufficiently large $d$; for the finitely many other $d$ the promises $N\le d^{\gamma}$ and $m\le d^{g(d)}$ bound $N$ and $m$ as well, and dense enumeration takes constant time.
Otherwise $N>d^{\gamma}$, and dense enumeration costs $\poly(N,d)\,m^d$.
Since $\log(N+2)\ge\gamma\log d$ and $\log m\le g(d)\log d$, we have
\[
m^{\epsilon d}\le(N+2)^{(\epsilon/\gamma)\,d\,g(d)} ,
\]
and therefore $m^d=m^{(1-\epsilon)d}\,m^{\epsilon d}$ is within the stated bound.
As $g(d)\to0$, this yields the stated sublinear term exponent, uniformly over all inputs in the promise.
\end{proof}

\subsection{Reduction to a binary generator at logarithmic degree}
\label{sec:src:10.2}\label{sec:src:10.2.1}

The advice of \cref{src:10.1:thm1} exists, and a search finds it, but the search is slow.
This subsection isolates what is missing for a uniform algorithm.
We state one explicit construction problem about binary tensors on $O(\log N)$ groups.
A solution of this problem in polynomial time would give MCZ in full generality: arbitrary $N$, arbitrary $m$ and arbitrary admissible partitions, with a term exponent that is sublinear in $d$.
The result is a conditional algorithm, and its premise is unproved.

The problem differs from the advice of \cref{sec:src:10.1} in three respects.
The alphabet is binary.
The number of groups ranges over a window of logarithmic length, where \cref{sec:src:10.1} used one chunk size.
The family may have as many as $2^{(1-\zeta)n}$ probes on $n$ binary groups, for a fixed $\zeta>0$, with no finer dependence on the scopes.
We say that a family of this size has rate saving $\zeta$; in general a family of at most $b^{(1-\zeta)n}$ probes on $n$ coordinates of alphabet $b$ has rate saving $\zeta$.

Fix $p$ and a rational $0<\eta<1$.
We use $\zeta=\eta/4$ and $\alpha=\eta/128$.
Put $s(N)=\lceil C_0\log_2(N+2)\rceil$ for a sufficiently large fixed $C_0$ depending only on $p$ and $\eta$, as in \cref{sec:src:10.1}.
Let $C_2$ be sufficiently large depending only on the same parameters.

\begin{problem}\label{src:10.2:prob1}
Given $N\ge1$ and an integer $n$ with $s(N)\le n\le C_2\log_2(N+2)$, generate, in time polynomial in $N$, a family of at most
\begin{equation}\label{eq:S15a:gen-size}
2^{(1-\zeta)n}
\end{equation}
rank-one probes on $n$ groups of binary alphabet, over a fixed explicit extension of $\F_p$ whose size is the least power of $p$ that is at least $2n$.
The family must hit every nonzero sum of at most $N$ partition products on those groups, where the factor scopes have size at most $(1-\eta/2)n$ and the factor entries range over the whole probe extension.
\end{problem}

We call \cref{src:10.2:prob1} the binary generator problem.

\begin{remark}\label{src:10.2:rem1}
Families of the cardinality \eqref{eq:S15a:gen-size} exist.
The counting argument of \cref{src:10.1:lem2}, with $s=n$, $b=2$ and $k=\lfloor(1-\eta/2)n\rfloor$, gives $A_n2^{\lfloor(1-\eta/2)n\rfloor}$ probes with $A_n=\poly_p(N,n)$, and choosing $C_0$ large gives $\log_2A_n\le\eta n/4$.
All dense tensor dimensions and all advice lengths here are polynomial in $N$.
The requirement of the problem is a deterministic generator that runs in polynomial time.
An existential family is not enough, and neither is a white-box zero test that runs in polynomial time at logarithmic degree.
These two statements do not imply the requirement.
\end{remark}

The theorem says that such a generator would reach the uniform target of \cref{src:10.1} with no promise on the input.

\begin{headline}
\begin{theorem}\label{src:10.2:thm1}
A positive solution of the binary generator problem implies MCZ over $\F_p$, for unrestricted admissible scopes, in deterministic time
\begin{equation}\label{eq:S15a:gen-time}
(N+2)^{O_{p,\eta}(1+d/\log(2d))}\,\poly_{p,\eta}(d,\log(2m))\,m^{(1-\eta/8)d},
\end{equation}
with a nonzero coefficient of the input as witness on rejection.
For all original alphabets above a constant threshold depending only on $\eta$, the term exponent in \eqref{eq:S15a:gen-time} can instead be a fixed constant.
\end{theorem}
\end{headline}

In particular the theorem has a term exponent that is sublinear in $d$, with no promise on $N$, on $m$, or on the number and crossing pattern of the partitions.
The only unproved premise is the generator of \cref{src:10.2:prob1}.
No passage from an algorithm to a lower bound is asserted unconditionally.

The proof follows the contraction schedule of \cref{sec:src:10.1}, with the generated family in place of the advice.
There are three cases.
For a large alphabet and a large degree we use balanced chunks of $s(N)$ groups at each bit level.
The family now has $2^{(1-\zeta)s}$ probes whatever the scope bound $h$ is, and the accounting uses only this rate saving.
For a large alphabet and a small degree no chunk of $s(N)$ groups fits into the $d$ groups, and a stage instead takes several bits from every group at once.
For a bounded alphabet no generator is needed.
Throughout, $h\le(1-\eta)d$ is the maximum original scope and $m_*=\lceil2^{16/\eta}\rceil$.
For $m>m_*$ we pad to $M=2^L$ with $L=\lceil\log_2m\rceil$, as in the proof of \cref{src:10.1:thm1}.
Every padded factor entry with an invalid original group label is zero, so the padded tensor has no nonzero coefficient outside the original grid.

\subsubsection{Large degrees}
\label{sec:src:10.2.2}

When $s(N)\le\alpha d$ the chunks of \cref{src:10.1:lem1} are available, and the schedule of \cref{sec:src:10.1} goes through with a single family.

\begin{lemma}\label{src:10.2:lem1}
Assume a positive solution of the binary generator problem.
Let $m>m_*$ and $s=s(N)\le\alpha d$.
Then there is a deterministic zero test with witness whose cost is
\[
\poly(N,d,L)\,M^{(1-\zeta+3\alpha)d}.
\]
\end{lemma}

\begin{proof}
Construct the deterministic sequential balanced chunks of size $s$ of \cref{src:10.1:lem1}, with leftover set $R$ and $r=\abs{R}\le2\alpha d$.
In each full chunk every block intersects in at most $(h/d+\alpha)s\le(1-\eta/2)s$ groups, and its intersection count differs from $\abs{B}s/d$ by at most $\alpha s$.
At each bit level we apply the one rank-one family produced by the generator for $n=s$ on each whole chunk, and we branch on the leftover bits individually.
All residuals remain sums of at most $N$ partition products over the extension, because the probes are rank one across bits of original groups and the contraction of distinct factors is independent; this is \cref{src:10.1:lem3}(i).
If a parent residual is nonzero, some slice on the current chunk is nonzero and a probe detects it, and if the parent is zero, every child is zero; this is \cref{src:10.1:lem3}(ii).
The same family is used repeatedly.
There is no need to generate a family for an individual residual or for an individual partition.

We count in exponents of $2$.
A whole chunk multiplies the number of branches by at most $2^{(1-\zeta)s}$, and a leftover bit by $2$.
So each completed bit level contributes at most $2^{(1-\zeta)(d-r)+r}\le2^{(1-\zeta+2\alpha)d}$ to the number of branches.
After $\ell$ completed bit levels and $u$ groups already processed in whole chunks of the current level, the branch exponent at the parent is at most
\[
\ell(1-\zeta+2\alpha)d+(1-\zeta)u .
\]
Its largest factor table has exponent at most
\[
(L-\ell)h-(h/d)u+\alpha u ,
\]
by the two-sided balance estimate \eqref{eq:S15a:chunk-balance}, as in the proof of \cref{src:10.1:thm1}.
Creating all children for the next full chunk adds at most $s$ to the sum of these two exponents.
Write $v=L-\ell-1\ge0$.
The cost exponent is bounded by
\begin{equation}\label{eq:S15a:gen-chunk-cost}
\ell(1-\zeta+2\alpha)d+vh+(1-u/d)h+(1-\zeta+\alpha)u+s .
\end{equation}
Because $h\le(1-\eta)d\le(1-\zeta)d$, the two middle terms that involve $u$ are at most $(1-\zeta)(d-u)+(1-\zeta+\alpha)u\le(1-\zeta+\alpha)d$.
Moreover $s\le\alpha d$ and $vh\le v(1-\zeta)d$.
So the cost of a chunk step is at most $2^{L(1-\zeta+2\alpha)d}$.
For the leftover branching we use the same expression at $u=d-r$, ignore the additional shrinking of the factor table, and add at most $r$ instead of $s$.
Since $r\le2\alpha d$, the cost is then at most $2^{L(1-\zeta+3\alpha)d}$.
Factors polynomial in $N$, $d$ and $L$ account for the scans of original and residual factor tables, the rank-one summations, the arithmetic in the extension, the number of stages, and the cost of the generator.
Thus the total bound is $\poly(N,d,L)\,M^{(1-\zeta+3\alpha)d}$.
It does not require a sharper family size that tracks the scope $h$.
A nonzero leaf yields a witness by \cref{src:10.1:lem4}, as in \cref{sec:src:10.1}.
\end{proof}

\subsubsection{Small degrees}
\label{sec:src:10.2.3}

When $s(N)>\alpha d$ there are too few groups for a chunk.
We enlarge the stage in the other direction, by contracting several binary digits of every group at once.

\begin{lemma}\label{src:10.2:lem2}
Assume a positive solution of the binary generator problem.
Let $m>m_*$ and $s(N)>\alpha d$.
Then there is a deterministic zero test with witness whose cost is polynomial in $N$, $d$ and $L$ times $2^{(1-\zeta)dL}$.
\end{lemma}

\begin{proof}
Set $a=\lceil s(N)/d\rceil$ and $n=ad$.
Then
\[
s(N)\le n<s(N)+d\le(1+1/\alpha)\,s(N)=O_{p,\eta}(\log(N+2)).
\]
This is in the interval of lengths allowed by the generator, after choosing $C_2$ large.
One full stage now contracts $a$ consecutive binary digits of every original group simultaneously.
The stage contains $n$ binary groups, namely the individual bits.
A stage slice is the restriction of a residual tensor to these $n$ bits, for a fixed setting of all other remaining bits.
Each original factor on $B$ depends on exactly $a\abs{B}$ of the bits of the stage, so the maximum scope of a stage slice is $ah\le(1-\eta)n$.
The closure of partition products under rank-one contractions holds even when a stage includes several bit coordinates from one original group.
Each local bit vector depends on that bit alone, and every entire original group belongs to just one factor of a term, which is all that \cref{src:10.1:lem3} uses.
The class of stage slices is therefore covered by the generator for this $n$.

After $j$ full batches the number of branches is at most $2^{(1-\zeta)jn}$, and the maximum factor table has at most $2^{h(L-ja)}$ entries.
Forming all children for another full batch costs, up to polynomial factors,
\[
2^{(1-\zeta)(j+1)n+h(L-ja)}\le2^{(1-\zeta)dL+n},
\]
since $h\le(1-\zeta)d$ and $n=ad$.
The factor $2^n$ is polynomial in $N$ in this case.
The last incomplete batch has fewer than $a$ bits per original group, hence fewer than $n$ bit coordinates altogether.
We branch exhaustively on them, or evaluate every remaining coefficient directly.
The cost is at most the previous parent bound times $2^n$, which is still polynomial in $N$ times $2^{(1-\zeta)dL}$.
This includes the case $L<a$, in which there are no full batches and the original padded grid already has fewer than $2^n$ positions.
Every nonzero leaf is reduced to a nonzero coefficient by \cref{src:10.1:lem4}: each bit vector is replaced by one of its two standard coordinate vectors while the contraction stays nonzero.
This costs polynomial factors times the original padded maximum table size, and it gives a valid original alphabet tuple.
\end{proof}

This lemma is the new part of the reduction for small degrees.
One does not need probe families on alphabets whose size grows polynomially in $N$, even when $d\ll\log N$.
Enlarging a stage by several bits, instead of enlarging its alphabet, handles all values of $N$ and $d$ with the same statement about binary families.

\subsubsection{Bounded alphabets and the proof of the theorem}
\label{sec:src:10.2.4}

For $2\le m\le m_*$ no generator is necessary, because the two unconditional tests of \cref{sec:src:10.1} already cover every number of terms.

\begin{proof}[Proof of \cref{src:10.2:thm1}]
Let $m>m_*$.
\Cref{src:10.2:lem1,src:10.2:lem2} give a cost of $\poly(N,d,L)\,M^{(1-\zeta+3\alpha)d}$ in both cases, since $2^{(1-\zeta)dL}=M^{(1-\zeta)d}$.
Here $M<2m$, so $M^{(1-\zeta+3\alpha)d}\le2^d\,m^{(1-\zeta+3\alpha)d}$.
The padding loss $2^d\le m^{\eta d/16}$ is absorbed, since $\zeta-3\alpha-\eta/16>\eta/8$.
The cost is therefore $\poly(N,d,\log(2m))\,m^{(1-\eta/8)d}$, with a fixed constant as term exponent.
The threshold $m_*$ depends only on $\eta$.

Let $2\le m\le m_*$.
When $N\le d^{\gamma}$ we use \cref{src:10.1:cor1}, with its uniform preprocessing, exponential in a power of $N$, absorbed; here $\gamma>0$ depends only on $p$ and $\eta$.
Otherwise dense enumeration costs $\poly(N,d)\,m^d$, and
\[
m^{(\eta/8)d}\le(N+2)^{O_{p,\eta}(d/\log(2d))}
\]
because $\log m$ is bounded and $\log(N+2)\ge\gamma\log d$.
The finitely many bounded degrees at which \cref{src:10.1:cor1} is not available are handled by the zero test of \cref{src:8.1} for a fixed number of groups, with a fixed polynomial term exponent.
Together with the two lemmas this proves \eqref{eq:S15a:gen-time}, and it proves the polynomial term bound for $m>m_*$.
\end{proof}

\subsection{Folded rank condensers for several chunks}
\label{sec:src:10.3}\label{sec:src:10.3.1}

The probe families of \cref{sec:src:10.1,sec:src:10.2} are found by search or are assumed to be given.
In this subsection we construct a family explicitly, for tensors about which more is known: some of their flattenings have small rank.
The flattening of a tensor across a set $C$ of groups is the matrix whose rows are indexed by the coordinates on $C$ and whose columns are indexed by the coordinates on the complement $\overline{C}$.
Partition products are a source of such tensors, because a factor whose scope is split unevenly by $C$ contributes little to the rank across $C$.

The construction encodes the coordinates of each chunk of groups as the exponents of one variable, and then substitutes multiples of a single variable $t$ for all these variables.
We call this folding.
A flattening of rank $R$ needs only $R$ different substitutions, and this is why the family is small.
We call the resulting family a folded rank condenser.
For one chunk of bounded rank this is the usual folded evaluation with two sides.
The statement below allows several chunks of bounded rank, and their savings multiply.

In this subsection the groups are binary, and $s$ denotes the number of chunks other than a distinguished chunk $C_0$, which we call the anchor.
A primitive element of a finite field is a generator of its multiplicative group.

\begin{theorem}\label{src:10.3:thm1}
Let $C_0,\dots,C_s$ partition $n$ binary groups into nonempty chunks, with $c_j=\abs{C_j}$.
Fix rank bounds $1\le R_j\le2^{c_j}$ for $j\neq0$.
Let $E$ be any finite field with
\[
\abs{E}>D+1,\qquad D=\sum_{j=0}^{s}(2^{c_j}-1),
\]
and let $\omega$ be a primitive element of $E$.
There is an explicit family of at most
\begin{equation}\label{eq:S15a:fold-size}
(D+1)\prod_{j=1}^{s}R_j
\end{equation}
rank-one probes that hits every nonzero tensor over $E$ whose flattening across $C_j\mid\overline{C_j}$ has rank at most $R_j$ for each $j\neq0$.
\end{theorem}

No basis that depends on the tensor is used to construct the probes.
For $s=1$ this is the usual folded evaluation construction with two sides, and the statement for several chunks yields cumulative savings.
The anchor chunk $C_0$ need not have bounded rank.

We describe the encoding.
Number the groups of a chunk $C_j$ as bit positions $k=0,\dots,c_j-1$.
A label $x\in\{0,1\}^{C_j}$ is then the binary expansion of the integer $e(x)=\sum_kx_k2^k$.
We encode the $2^{c_j}$ coefficients of the chunk as the ordinary univariate monomials $z_j^{e(x)}$ of degrees $0,\dots,2^{c_j}-1$.
A tensor on the chunk $C_j$ becomes a polynomial in $z_j$ of degree at most $2^{c_j}-1$, and we write $V_{C_j}$ for the space of these polynomials.
A tensor $H$ on all $n$ groups becomes the polynomial
\[
H(z_0,\dots,z_s)=\sum_{x}H[x]\prod_{j=0}^{s}z_j^{e(x_{C_j})} ,
\]
of degree at most $2^{c_j}-1$ in each $z_j$.

The proof rests on one determinant, which shows that the shifts $t\mapsto\omega^at$ separate the elements of any subspace of polynomials.

\begin{lemma}\label{src:10.3:lem1}
Let $W$ be an $r$-dimensional subspace of the univariate polynomials of degree at most $2^{c}-1$ over $E$, and let $\omega\in E$ have multiplicative order greater than $2^{c}-1$.
Choose a basis $f_1,\dots,f_r$ of $W$ with distinct degrees $d_i$ by ordinary coefficient elimination.
The matrix
\[
M_W(t)_{a,i}=f_i(\omega^at),\qquad0\le a<r,
\]
has nonzero determinant over $E(t)$.
\end{lemma}

\begin{proof}
The determinant is a polynomial in $t$ of degree at most $\sum_id_i$.
Its coefficient of $t^{\sum_id_i}$ comes from the leading terms of the $f_i$.
It is the product of the leading coefficients times the determinant of the matrix $(\omega^{ad_i})_{a,i}$, which is the Vandermonde determinant on the elements $\omega^{d_i}$.
Their distinctness follows from $\operatorname{ord}(\omega)>2^{c}-1$, because the $d_i$ are distinct integers between $0$ and $2^{c}-1$.
So the coefficient is nonzero.
This proof works in every characteristic.
\end{proof}

\begin{proof}[Proof of \cref{src:10.3:thm1}]
Let $H$ be a nonzero tensor with the stated ranks.
For $j\neq0$ let $W_j\subseteq V_{C_j}$ be its column space on the chunk $C_j$, that is, the column space of the flattening across $C_j\mid\overline{C_j}$.
Its dimension $r_j$ is at most $R_j$.
Then $H$ lies in $V_{C_0}\otimes\bigotimes_{j\neq0}W_j$.
To see this, extend a basis of each $W_j$ to a basis of its chunk space and expand $H$ in the product basis; for each $j$ separately, no coefficient outside $W_j$ can occur along that chunk.
For each $j\ne0$ choose a basis $f_{j,1},\dots,f_{j,r_j}$ of $W_j$ with distinct degrees.
In the polynomial encoding we can write
\[
H(z_0,\dots,z_s)=\sum_{i_1,\dots,i_s}P_{i_1,\dots,i_s}(z_0)\prod_{j=1}^{s}f_{j,i_j}(z_j),
\]
with coefficient polynomials $P_{i_1,\dots,i_s}$ that are not all zero.

For every tuple $0\le a_j<R_j$ form the univariate polynomial $H(t,\omega^{a_1}t,\dots,\omega^{a_s}t)$.
These polynomials cannot all be zero.
Restrict each shift range to $0\le a_j<\dim W_j$.
For these tuples
\[
H(t,\omega^{a_1}t,\dots,\omega^{a_s}t)=\sum_{i_1,\dots,i_s}P_{i_1,\dots,i_s}(t)\prod_{j=1}^{s}M_{W_j}(t)_{a_j,i_j} ,
\]
which is the entry with index $(a_1,\dots,a_s)$ of the vector obtained by applying $\bigotimes_{j}M_{W_j}(t)$ to the vector of the $P_{i_1,\dots,i_s}(t)$.
The order of $\omega$ is $\abs{E}-1>D\ge2^{c_j}-1$, so every $M_{W_j}(t)$ is invertible over $E(t)$ by \cref{src:10.3:lem1}.
If all the polynomials vanished, multiplying by the inverses of all the $M_{W_j}(t)$ would force all the coefficient polynomials $P_{i_1,\dots,i_s}(t)$ to be zero.

Each univariate polynomial has degree at most $D$, so one of any $D+1$ distinct field elements detects a nonzero one.
The family consists of the evaluations of these polynomials at $D+1$ fixed distinct elements $t_0\in E$, for all tuples of shifts, and its size is \eqref{eq:S15a:fold-size}.
The resulting probe is rank one across the original binary groups.
Evaluating the encoding at $z_j=\omega^{a_j}t_0$ sends $z_j^{e(x)}$ to $\prod_k\bigl((\omega^{a_j}t_0)^{2^k}\bigr)^{x_k}$.
So on bit position $k$ of chunk $j$ the two entries of the probe are $\bigl(1,(\omega^{a_j}t_0)^{2^k}\bigr)$, with $a_0=0$.
This proves the theorem.
\end{proof}

For partition products the ranks used in \eqref{eq:S15a:fold-size} can be bounded without any access to the tables.
We write $(x)_+=\max(x,0)$.

\begin{corollary}\label{src:10.3:cor1}
In the setting of \cref{src:10.3:thm1}, put
\[
r_{\pi,j}=\sum_{B\in\pi}\min\bigl(\abs{B\cap C_j},\abs{B\setminus C_j}\bigr)
\]
for a partition $\pi$ of the $n$ groups and $j\neq0$.
Across $C_j\mid\overline{C_j}$ a single product over $\pi$ has rank at most $2^{r_{\pi,j}}$.
Thus for a sum of at most $N$ products one may set
\[
R_j=\min\bigl(2^{c_j},\,N2^{\max_\pi r_{\pi,j}}\bigr),
\]
where $\pi$ runs over the partitions of the terms.
With the largest chunk as anchor, the logarithm of \eqref{eq:S15a:fold-size} is at most
\begin{equation}\label{eq:S15a:fold-log}
n-\sum_{j=1}^{s}\bigl(c_j-\max_\pi r_{\pi,j}-\log_2N\bigr)_{+}+\log_2(s+1).
\end{equation}
\end{corollary}

\begin{proof}
Across $C_j\mid\overline{C_j}$ the factor on a block $B$ is a matrix with $2^{\abs{B\cap C_j}}$ rows and $2^{\abs{B\setminus C_j}}$ columns.
We express each such local matrix as a sum of rank-one matrices whose number is at most its shorter dimension, and multiply these expressions over the blocks of $\pi$.
This writes the product as a sum of at most $2^{r_{\pi,j}}$ tensors that have rank one across the cut.
A sum of at most $N$ products has rank at most $N2^{\max_\pi r_{\pi,j}}$, and the rank is at most $2^{c_j}$ in any case.
For the last claim let $C_0$ be a largest chunk.
Then $D+1\le(s+1)2^{c_0}$, and $\log_2R_j=c_j-(c_j-\max_\pi r_{\pi,j}-\log_2N)_+$.
Adding these bounds and using $\sum_{j=0}^{s}c_j=n$ gives \eqref{eq:S15a:fold-log}.
\end{proof}

\begin{remark}\label{src:10.3:rem1}
In the logarithmic binary window of \cref{src:10.2:prob1}, one field can be chosen once for all cases.
Let $n_{\max}=\lceil C_2\log_2(N+2)\rceil$, where $C_2$ is the constant of that problem, and choose $\abs{E_N}$ to be the least power of $p$ exceeding $2^{n_{\max}+1}$.
This field is large enough for \cref{src:10.3:thm1} at every length $n\le n_{\max}$.
Indeed $D+1\le2^n$ by repeated merging of nonempty chunks, since $(2^{c}-1)+(2^{c'}-1)\le2^{c+c'}-1$.
An irreducible polynomial is constructed deterministically by trial division by monic factors, and a primitive element by enumerating the nonzero candidates and their multiplicative orders.
This costs time polynomial in $\abs{E_N}$, hence polynomial in $N$.
Primitive elements exist by the elementary fact that a finite subgroup of the multiplicative group of a field is cyclic.
The least common multiple of all element orders is itself attained as the order of an element, by multiplying elements whose orders are the maximal prime powers, and the bound on the number of roots of a polynomial forces this least common multiple to be the group order.
No assumption on the size of the original field is made.
\end{remark}

\begin{remark}\label{src:10.3:rem2}
\Cref{src:10.3:thm1,src:10.3:cor1} provide a fully explicit and oblivious analogue of compression by a common flattening rank, including the cumulative savings from disjoint chunks.
Here oblivious means that the probes do not depend on the tensor.
The result does not replace conditions of low rank that are specific to a term by a common bound for free.
In particular \eqref{eq:S15a:fold-log} gives no positive rate saving if every candidate chunk has a possible input term of nearly full rank.
\end{remark}

The construction does not use that the groups are binary.
In \cref{sec:src:10.4} it is applied to groups of a bounded alphabet $b$, and we state the general form.
The only change is that the labels of a chunk are read as the digits of an integer in base $b$.

\begin{proposition}\label{loc:S15a:fold-general}
Let $b\ge2$, and let $C_0,\dots,C_s$ partition $n$ groups of alphabet $b$ into nonempty chunks, with $c_j=\abs{C_j}$.
Fix rank bounds $1\le R_j\le b^{c_j}$ for $j\neq0$.
Let $E$ be any finite field with
\[
\abs{E}>D+1,\qquad D=\sum_{j=0}^{s}(b^{c_j}-1),
\]
and let $\omega$ be a primitive element of $E$.
There is an explicit family of at most
\[
(D+1)\prod_{j=1}^{s}R_j
\]
rank-one probes that hits every nonzero tensor over $E$ whose flattening across $C_j\mid\overline{C_j}$ has rank at most $R_j$ for each $j\neq0$.
For $b=2$ this is \cref{src:10.3:thm1}.
\end{proposition}

\begin{proof}
Number the groups of a chunk $C_j$ as positions $k=0,\dots,c_j-1$.
A label $x\in\{0,\dots,b-1\}^{C_j}$ is the expansion in base $b$ of the integer $e(x)=\sum_kx_kb^k$, and $x\mapsto e(x)$ is a bijection onto $\{0,\dots,b^{c_j}-1\}$.
We encode a tensor $H$ on the $n$ groups as the polynomial
\[
H(z_0,\dots,z_s)=\sum_{x}H[x]\prod_{j=0}^{s}z_j^{e(x_{C_j})} ,
\]
of degree at most $b^{c_j}-1$ in each $z_j$, and we write $V_{C_j}$ for the space of polynomials in $z_j$ of degree at most $b^{c_j}-1$.
Distinct labels give distinct monomials, so $H$ is zero as a tensor if and only if it is zero as a polynomial.

The determinant of \cref{src:10.3:lem1} is needed for these degrees.
Let $W$ be a subspace of dimension $r$ of the polynomials of degree at most $\Delta$ in one variable over $E$, and let $\omega$ have multiplicative order greater than $\Delta$.
Choose a basis $f_1,\dots,f_r$ of $W$ with distinct degrees $d_i$ by coefficient elimination.
The determinant of the matrix $M_W(t)$ with entries $f_i(\omega^at)$, $0\le a<r$, is a polynomial in $t$ of degree at most $\sum_id_i$.
Its coefficient of $t^{\sum_id_i}$ is the product of the leading coefficients of the $f_i$ times the Vandermonde determinant on the elements $\omega^{d_i}$.
These elements are distinct, because the $d_i$ are distinct integers between $0$ and $\Delta$ and the order of $\omega$ exceeds $\Delta$.
So $M_W(t)$ has nonzero determinant over $E(t)$.

Let $H$ be a nonzero tensor with the stated ranks.
For $j\neq0$ let $W_j\subseteq V_{C_j}$ be the column space of its flattening across $C_j\mid\overline{C_j}$, of dimension $r_j\le R_j$.
Then $H$ lies in $V_{C_0}\otimes\bigotimes_{j\neq0}W_j$: extend a basis of each $W_j$ to a basis of $V_{C_j}$ and expand $H$ in the product basis; for each $j$ separately, no basis vector outside $W_j$ can occur along the chunk $C_j$.
Choose a basis $f_{j,1},\dots,f_{j,r_j}$ of each $W_j$ with distinct degrees and write
\[
H(z_0,\dots,z_s)=\sum_{i_1,\dots,i_s}P_{i_1,\dots,i_s}(z_0)\prod_{j=1}^{s}f_{j,i_j}(z_j),
\]
with polynomials $P_{i_1,\dots,i_s}$ that are not all zero.
For tuples of shifts with $0\le a_j<r_j$,
\[
H(t,\omega^{a_1}t,\dots,\omega^{a_s}t)=\sum_{i_1,\dots,i_s}P_{i_1,\dots,i_s}(t)\prod_{j=1}^{s}M_{W_j}(t)_{a_j,i_j} ,
\]
which is the entry with index $(a_1,\dots,a_s)$ of the vector obtained by applying $\bigotimes_jM_{W_j}(t)$ to the vector of the polynomials $P_{i_1,\dots,i_s}(t)$.
The order of $\omega$ is $\abs{E}-1>D\ge b^{c_j}-1$, so every $M_{W_j}(t)$ is invertible over $E(t)$ by the previous paragraph with $\Delta=b^{c_j}-1$.
If all these polynomials in $t$ were zero, applying the inverses would give $P_{i_1,\dots,i_s}=0$ for all indices, which is not the case.
Hence $H(t,\omega^{a_1}t,\dots,\omega^{a_s}t)$ is a nonzero polynomial for some tuple with $0\le a_j<r_j\le R_j$.

Each of these polynomials has degree at most $D$, so a nonzero one is nonzero at one of any $D+1$ distinct elements of $E$.
Fix $D+1$ distinct elements $t_0\in E$.
The family consists of the evaluations $H\mapsto H(t_0,\omega^{a_1}t_0,\dots,\omega^{a_s}t_0)$, for these $t_0$ and all tuples of shifts $0\le a_j<R_j$.
It has $(D+1)\prod_{j\ge1}R_j$ members, and by the above it hits $H$.
Each member is a rank-one probe on the $n$ groups.
Indeed, with $a_0=0$, evaluating at $z_j=\omega^{a_j}t_0$ sends $z_j^{e(x)}$ to $\prod_k\bigl((\omega^{a_j}t_0)^{b^k}\bigr)^{x_k}$, so on position $k$ of the chunk $C_j$ the probe has the vector with entries $(\omega^{a_j}t_0)^{yb^k}$, $0\le y<b$.
\end{proof}

\subsection{Fractional cut margins and fast folded coefficients}
\label{sec:src:10.4}\label{sec:src:10.4.1}

The condensers of \cref{sec:src:10.3} need a cut across which every term has low rank.
For a partition product this is a question about how the cut splits the blocks.
If a cut $A\mid A^c$ of the groups splits a block $B$ into parts of sizes $\abs{B\cap A}$ and $\abs{B\setminus A}$, the block contributes at most the smaller of the two numbers to the exponent of the rank, as in \cref{src:10.3:cor1}.
The smaller number is $\abs{B}/2$ minus the deviation of $\abs{B\cap A}$ from $\abs{B}/2$.
So a term has low rank across the cut when the deviations of its blocks add up to a constant fraction of $d$.

In this subsection the input comes with a promise of this kind in a fractional form.
There is a weighting of the groups, of total weight zero, under which the blocks of every supplied partition have large total deviation.
The weighting is not part of the input, and the algorithm never finds it.
Under this promise the main theorem gives a term exponent $O(\log d)$ for every alphabet, and a constant term exponent for large alphabets.
The second half of the subsection contains an algorithm of independent use, which computes all the folded polynomials of \cref{sec:src:10.3} as lists of coefficients by fast polynomial arithmetic.
The subsection ends with an explicit list of cuts that has no common fractional margin, which limits any rank accounting based on one common cut.

Fix $p$ and rational constants $0<\eta<1$ and $0<\gamma<1/2$.
Let $F=\sum_{a=1}^{N}\prod_{B\in\pi_a}f_{a,B}$ be an input on $d$ groups of alphabet $m\ge2$ as in \cref{sec:src:10.2}, with all scopes of size at most $h\le(1-\eta)d$.

\begin{definition}\label{src:10.4:def1}
For a real vector $w\in[-1/2,1/2]^d$ and a partition $\pi$ of the $d$ groups write
\[
D_\pi(w)=\sum_{B\in\pi}\,\Bigl\lvert\sum_{i\in B}w_i\Bigr\rvert .
\]
We call $w$ a fractional cut and $D_\pi(w)$ the margin of $\pi$ under $w$.
\end{definition}

An integral cut $A$ corresponds to the vector with $w_i=1/2$ for $i\in A$ and $w_i=-1/2$ otherwise.
For this vector $\sum_{i\in B}w_i=\abs{B\cap A}-\abs{B}/2$ is the deviation of the block $B$ from an even split, and the condition $\sum_iw_i=0$ says that the cut is balanced.

The theorem says that a common fractional margin is enough for a term exponent $O(\log d)$, although the fractional cut is unknown.

\begin{theorem}\label{src:10.4:thm1}
Assume there exists a vector $w\in[-1/2,1/2]^d$ with $\sum_iw_i=0$ and $D_{\pi_a}(w)\ge\gamma d$ for every term.
The input does not contain $w$, nor block unions, templates, or their orientations.
\begin{enumerate}[label=(\roman*)]
\item A deterministic zero test, whose witness is a nonzero coefficient of the original input, has time
\begin{equation}\label{eq:S15a:margin-time}
(N+2)^{O_{p,\eta,\gamma}(\log(2d))}\,\poly_{p,\eta,\gamma}(d,\log(2m))\,m^{(1-\epsilon)d},
\end{equation}
with fixed $\epsilon>0$.
\item For all $m$ above a constant threshold depending only on $p,\eta,\gamma$, the term exponent in \eqref{eq:S15a:margin-time} can be replaced by a constant depending only on the fixed parameters.
\item If the witness, rounded to a constant denominator, is supplied, the chunk construction of the proof instead remains polynomial in $N$ and $d$, and it gives a fixed polynomial term exponent for every $m$.
A supplied rational vector can be rounded in time polynomial in its encoding length.
\end{enumerate}
In particular the term exponent is $o(d)$ over every alphabet.
\end{theorem}

The block unions mentioned in the theorem are the sets $U_\pi$ that appear in the proof.
Templates are supplied auxiliary data in an earlier result, \cref{app:PH1:templates}, which treats a mixed family of partitions made of small blocks and of cuts near a template.
The condition of \cref{src:10.4:thm1} covers that family without requiring supplied templates, and it is strictly more general in its cut geometry.
The following example shows this, and it uses only that the cuts near one template of radius $\lambda$ lie in a Hamming ball of radius $\lambda d$.

\begin{example}\label{src:10.4:ex1}
Fix a set $P$ of half of the groups, and include every balanced half cut $A\mid A^c$ with $\abs{A\cap P}=(1/4+c)d$, for one fixed $0<c<1/4$ and with integral sizes.
The vector $w$ that equals $+1/2$ on $P$ and $-1/2$ off $P$ has sum zero, and
\[
\sum_{i\in A}w_i=\tfrac12\bigl(\abs{A\cap P}-\abs{A\setminus P}\bigr)=cd ,
\qquad\text{so}\qquad
D_{A\mid A^c}(w)=2cd .
\]
For a fixed sufficiently small template radius, no bounded number of such templates can cover the whole list of cuts.
A cut of the list is given by a subset of $P$ of size $(1/4+c)d$ and a subset of the complement of $P$ of size $(1/4-c)d$, so there are
\[
\binom{d/2}{(1/4+c)d}^{2}=2^{H_2(1/2+2c)d-O(\log d)}
\]
choices, whereas a Hamming ball of radius $\lambda d$ has at most $2^{H_2(\lambda)d+O(\log d)}$ choices.
Here $H_2$ is the binary entropy, and the elementary binomial bounds follow from the binomial expansion at the optimizing probability.
Complements and the empty and full unions do not alter the conclusion for balanced templates with a sufficiently small radius.
Every factor scope can be $d/2$, so this is not an example with small block mass.
\end{example}

The three parts of \cref{src:10.4:thm1} are proved by three routes.
For part (i) the contractions must be scheduled without knowledge of $w$.
The balanced chunks of \cref{src:10.1:lem1} are replaced by the buckets of a hash function with limited independence.
There are few enough such hash functions to try them all, and one of them splits every block evenly among its buckets, together with every set that matters for the unknown $w$.
In each bucket a common cut with a margin then exists.
It is found by trying all cuts of the bucket, and the folded condenser with two sides gives a hitting family with a fixed rate saving.
For part (iii) the vector is known, and the chunks of \cref{src:10.1:lem1} can be used directly.
For part (ii) we enumerate all candidate vectors on a fixed grid, which is affordable when the alphabet is large, and apply the algorithm of \cref{src:10.4:prop1} to one cut of all the bits.

All three routes start by moving the witness to a grid.

\begin{lemma}\label{src:10.4:lem1}
Let $w\in[-1/2,1/2]^d$ have $\sum_iw_i=0$, let $Q_0$ be an even positive integer, and set $y_i=1/2+w_i$.
Then $Q_0y_i$ can be rounded up or down to integers $z_i\in[0,Q_0]$ with sum $Q_0d/2$, with coordinate error less than one.
Replacing $w_i$ by $z_i/Q_0-1/2$ keeps the sum zero and loses at most $d/Q_0$ in each $D_\pi$.
\end{lemma}

\begin{proof}
The numbers $Q_0y_i$ lie in $[0,Q_0]$ and their sum is the integer $Q_0d/2$.
The sum of their floors and the sum of their ceilings bracket that integer.
So we can take $z_i$ to be the floor for some coordinates and the ceiling for the others, in such a way that the sum is $Q_0d/2$.
The new vector differs from $w$ by less than $1/Q_0$ in each coordinate.
By the triangle inequality, $D_\pi$ changes by at most the sum of these differences, which is at most $d/Q_0$.
\end{proof}

Choose an even integer $Q_0\ge32/\gamma$ independent of $d$, $N$ and $m$.
By \cref{src:10.4:lem1} we may assume, for the proof, a witness $w$ with at most $J=Q_0+1$ different entries, with sum zero, and with $D_\pi(w)\ge\gamma d/2$ for every supplied partition $\pi$.
Let $C_1,\dots,C_J$ be its weight classes, where empty classes are allowed, with weights $v_j\in[-1/2,1/2]$.
For each supplied partition $\pi$ choose $U_\pi$ to be the union of the blocks of $\pi$ with positive total weight.
The block sums of $\pi$ add up to zero, so the positive ones add up to half of the margin:
\[
\sum_{i\in U_\pi}w_i=D_\pi(w)/2\ge\gamma d/4 .
\]
The sets $C_j$ and $U_\pi$ are only existential until stated otherwise.

\subsubsection{Scheduling with an unknown vector}
\label{sec:src:10.4.2}

We give a deterministic replacement for the sequential balancing of \cref{src:10.1:lem1} when the auxiliary weight classes and the union witnesses are not known.
The method of conditional expectations in that lemma needs the list of sets that are to be balanced.
Here part of the list is unknown, so we use a small explicit family of candidate splittings and show that one member balances every set of the list.
Hash functions with limited independence give such a family.

Fix very small constants $\zeta\le\min(\eta/4,\gamma/64)$ and $\alpha\le\zeta/32$.
Put $\tau\le\min(1/4,\alpha/4,\gamma/(64J))$.
Choose $r=\lceil C_3\log_2((N+2)(d+2))\rceil$ and $s_0=\lceil C_4r\rceil$, where the constants $C_3$ and $C_4$ are sufficiently large depending only on the fixed parameters.
Assume for now that $s_0\le\alpha d/4$.
Choose the largest power of two $q\le d/s_0$, so that the mean bucket size $s'=d/q$ satisfies $s_0\le s'<2s_0$.

Let $E_0=\F_{2^t}$ for $t=\lceil\log_2d\rceil$, and label the original groups by distinct elements of $E_0$.
A hash function is a polynomial over $E_0$ of degree less than $2r$, and we enumerate all of them.
In the present case $2r\le d$, because $s_0\ge C_4r$ and $s_0\le\alpha d/4$.
The bucket label of a group is a fixed projection of the value of the polynomial at the group to $\log_2q$ binary coefficient coordinates in a field basis.
So a hash function distributes the groups among $q$ buckets.
Uniform random coefficients make the evaluations at any at most $2r$ distinct groups independent uniform field elements, by the ordinary Vandermonde interpolation matrix, and hence their bucket labels are independent uniform labels.
The number of candidate hash functions is $\abs{E_0}^{2r}=d^{O(\log(Nd+2))}$.

The count of a set in a bucket is controlled by a moment estimate that uses only this limited independence.

\begin{lemma}\label{src:10.4:lem2}
Let $X$ be the number of elements of a fixed set $B$ of original groups that fall into a fixed bucket, under a hash function with uniform random coefficients, and let $\mu=\abs{B}/q$.
If $\mu\le s'$ and $s'\ge r$, then the centered moment of order $2r$ of $X$ is at most $(6rs')^r$, and consequently
\[
\Pr\bigl(\abs{X-\mu}>\tau s'\bigr)\le\bigl(6r/(\tau^2s')\bigr)^r .
\]
\end{lemma}

\begin{proof}
The count $X$ is a sum of $\abs{B}$ indicator variables with success probability $1/q$, and any $2r$ of them are independent.
Its even centered moment of order $2r$ is that of a binomial variable with $\abs{B}$ trials and success probability $1/q$, since this moment uses at most $2r$ distinct independent variables in each term.
Expand the power of the sum of the centered Bernoulli variables.
Terms with a singleton index vanish.
A term involving $u\le r$ distinct indices has absolute expectation at most $q^{-u}$, as all its powers have degree at least two and each centered Bernoulli variable has absolute value at most one and second moment at most $1/q$.
The number of ordered terms with $u$ distinct indices is at most $\abs{B}^uu^{2r}/u!$.
Thus the total is at most
\[
\sum_{u=1}^{r}(s')^u\,u^{2r}/u!\le r\,e^r(s'r)^r\le(6rs')^r ,
\]
using $\mu\le s'$, $u!\ge(u/e)^u$ and $s'\ge r$.
The tail bound follows from Markov's inequality applied to $(X-\mu)^{2r}$.
\end{proof}

The next lemma states what the search will find.
For a bucket $P$, a cut $A\subseteq P$ and a partition $\pi$ we write
\[
D_{\pi|_P}(A)=\sum_{B\in\pi}\,\Bigl\lvert\,\abs{A\cap B}-\tfrac12\abs{B\cap P}\Bigr\rvert ,
\]
the sum of the absolute deviations from half size within the blocks, for the integral cut $A$ of $P$.

\begin{lemma}\label{src:10.4:lem3}
Assume $s_0\le\alpha d/4$.
If $C_3$ and $C_4$ are large enough, there is a hash function in the enumerated family such that every bucket $P$, of size $c$, has the following properties.
\begin{enumerate}[label=(\alph*)]
\item $(1-\tau)s'\le c\le(1+\tau)s'$.
\item For every original block $B$,
\begin{equation}\label{eq:S15a:bucket-balance}
\bigl\lvert\,\abs{B\cap P}-\abs{B}c/d\,\bigr\rvert\le2\tau s'\le\alpha c .
\end{equation}
\item There exists a cut $A\subset P$ with
\begin{equation}\label{eq:S15a:bucket-cut}
\bigl\lvert\,\abs{A}-c/2\,\bigr\rvert\le\gamma c/32,
\qquad
D_{\pi|_P}(A)\ge\gamma c/8\quad\text{for every supplied partition }\pi .
\end{equation}
\end{enumerate}
In particular all bucket sizes are nonzero, logarithmic in $N$ and $d$, and at most $\alpha d$.
\end{lemma}

\begin{proof}
Take the coefficients of the hash polynomial uniformly at random.
Every set $B$ of groups has $\mu=\abs{B}/q\le d/q=s'$, and $s'\ge s_0\ge r$.
By \cref{src:10.4:lem2} and the choice of $C_4$, for a fixed set and a fixed bucket
\[
\Pr\bigl(\abs{X-\mu}>\tau s'\bigr)\le\bigl(6r/(\tau^2s')\bigr)^r\le4^{-r} .
\]
This uses only limited independence, and it applies also to the whole group set.
We apply the bound simultaneously to every original block, the whole group set, each weight class $C_j$, and each $C_j\cap U_\pi$.
There are at most $Nd+1+J(N+1)$ such sets and $q\le d$ buckets.
By the choice of $C_3$, the failure probability in the union bound is less than one.
Thus one hash function satisfies all these count tolerances, and we fix it.

Let $P$ be one of its buckets and $c$ its size.
The tolerance for the whole group set, whose mean count is $d/q=s'$, gives (a).
For an original block $B$, the count $\abs{B\cap P}$ differs from $\abs{B}/q$ by at most $\tau s'$, and $\abs{B}/q=\abs{B}s'/d$ differs from $\abs{B}c/d$ by at most $\tau s'$ as well.
This gives the first inequality of \eqref{eq:S15a:bucket-balance}.
The second holds because $\tau\le\alpha/4$ and $c\ge3s'/4$; in any case it can be arranged by decreasing $\tau$.
Since $s_0\le s'<2s_0$, the bucket sizes are nonzero, logarithmic in $N$ and $d$, and at most $(1+\tau)2s_0\le\alpha d$.

For (c), the tolerances for the weight classes imply
\[
\Bigl\lvert\sum_{i\in P}w_i\Bigr\rvert=\Bigl\lvert\sum_{j}v_j\bigl(\abs{C_j\cap P}-\abs{C_j}/q\bigr)\Bigr\rvert\le J\tau s'/2\le\gamma s'/128 ,
\]
because $\sum_jv_j\abs{C_j}=\sum_iw_i=0$ and $\abs{v_j}\le1/2$.
In the same way the tolerances for the sets $C_j\cap U_\pi$ imply
\[
\sum_{i\in P\cap U_\pi}w_i\ge\frac1q\sum_{i\in U_\pi}w_i-J\tau s'/2\ge\gamma s'/4-\gamma s'/128 .
\]
Choose an integral cut $A\subset P$ by including each $i\in P$ independently with probability $1/2+w_i$.
The expectation of $\abs{A}$ is $c/2+\sum_{i\in P}w_i$, and the expectation of $\abs{A\cap U_\pi}$ is $\abs{P\cap U_\pi}/2+\sum_{i\in P\cap U_\pi}w_i$.
Each of these counts is a sum of at most $c$ independent Bernoulli variables.
The elementary exponential bound for bounded variables, which follows from the moment bound $e^{\lambda^2/8}$ for one centered Bernoulli variable as in the proof of \cref{src:10.1:lem1}, gives probability at most $2\exp(-2(\gamma s'/64)^2/c)$ that any one of the whole bucket count or the union intersection counts differs from its expectation by more than $\gamma s'/64$.
A union bound over these $N+1$ sets is below one, since $s'\ge C_4r$.
Hence there exists a cut in every bucket for which all $N+1$ deviations are at most $\gamma s'/64$.
For this cut the first deviation, of $\abs{A}$ from $c/2$, is at most $3\gamma s'/128$.
Each union imbalance satisfies
\[
\abs{A\cap U_\pi}-\tfrac12\abs{P\cap U_\pi}\ge\gamma s'/4-\gamma s'/128-\gamma s'/64=29\gamma s'/128 .
\]
The left side is the sum of $\abs{A\cap B}-\abs{B\cap P}/2$ over the blocks $B$ in the union $U_\pi$, so the triangle inequality over these blocks gives $D_{\pi|_P}(A)\ge29\gamma s'/128$.
With $3s'/4\le c\le5s'/4$ these two estimates give \eqref{eq:S15a:bucket-cut}.
\end{proof}

The algorithm works without the witness.
It enumerates the hash polynomials.
It rejects those whose bucket sizes violate (a) or whose counts of original blocks violate \eqref{eq:S15a:bucket-balance}.
For each remaining bucket it enumerates all its $2^c$ integral cuts until one passes \eqref{eq:S15a:bucket-cut} on the induced list of partitions.
The hash function of \cref{src:10.4:lem3} passes these checks, so the search ends with a hash function and one cut for each of its buckets.
The enumeration is deterministic, and it never computes or searches for $w$, $C_j$ or $U_\pi$.
Every bucket has size $O(\log(Nd+2))$.
Hash functions with a bucket size outside the stipulated range are excluded before the local enumeration, which keeps all checks polynomial in $N$ and $d$ per hash function.
The total preprocessing is $(N+2)^{O(\log(2d))}d^{O(\log(2d))}$ bit operations.

We now use the buckets.
Let $b\ge2$ be a fixed local alphabet, and consider a bucket $P$ of size $c$ with a cut $A$ that satisfies \eqref{eq:S15a:bucket-cut}.
Take a tensor on $c$ coordinates of alphabet $b$, one for each group of $P$, that is a sum of at most $N$ partition products over the partitions induced on $P$.
Across the cut, a product over $\pi$ has rank at most $b$ to the power $\sum_{B}\min(\abs{A\cap B},\abs{(B\cap P)\setminus A})=c/2-D_{\pi|_P}(A)$.
So the cut gives the rank bound $Nb^{c/2-\gamma c/8}$ across it, and its larger side has at most $c/2+\gamma c/32$ groups.

We use the folded condenser with two sides for groups of alphabet $b$.
This is \cref{loc:S15a:fold-general} with $s=1$, where the anchor is the larger side of the cut and the other chunk is the smaller side; for $b=2$ it is \cref{src:10.3:thm1} with $s=1$.
A label $x$ of a chunk is encoded by the exponent $\sum_kx_kb^k$, the degree bound is $D=\sum_j(b^{c_j}-1)$, and the family has $(D+1)R$ probes for a rank bound $R$ across the cut.
For our cut it has at most
\[
2b^{c/2+\gamma c/32}\cdot Nb^{c/2-\gamma c/8}=2Nb^{(1-3\gamma/32)c}
\]
probes.
Decrease $\zeta$ if necessary and enlarge $C_4$ to absorb $2N$, which gives a family of at most $b^{(1-\zeta)c}$ probes.
A common extension that is large enough for every bucket has cardinality polynomial in $N$ and $d$ for fixed $b$.
We generate it and each local family deterministically, as in \cref{src:10.3:rem1}.

We apply these probes one digit level at a time, in bucket order, using binary digits for large $m$, or one digit of alphabet $b=m$ for bounded $m$.
The closure under rank-one contraction and the extraction of an original witness, \cref{src:10.1:lem3,src:10.1:lem4}, do not change.
In the hash case all coordinates are in full buckets, and there is no leftover.
Let $M=b^L$ be the padded alphabet.
After $\ell$ full digit levels and $u$ groups of the next level, the number of parent branches is at most $b^{\ell(1-\zeta)d+(1-\zeta)u}$, and the parent factor tables have size at most $b^{(L-\ell)h-hu/d+\alpha u}$ by the block balance \eqref{eq:S15a:bucket-balance}.
Creating the children for the next bucket adds at most $\alpha d$ to the sum of the exponents.
The resulting exponent is at most $L(1-\zeta+2\alpha)d$.
To see this use $h\le(1-\eta)d\le(1-\zeta)d$, $u\le d$ and $L\ge1$, in the same way as for \eqref{eq:S15a:gen-chunk-cost}.
The padding loss is absorbed for large enough $m$, as before.

Suppose now that the premise $s_0\le\alpha d/4$ fails.
Then $d=O(\log(N+2))$; for large $d$ the term $\log d$ in $s_0$ is absorbed, and the finitely many bounded degrees are included in the constant.
For bounded $m$ we may use full enumeration, since $d=O(\log N)$ makes $m^d$ polynomial in $N$.
For large $m$ we batch
\[
a=\max\bigl(\lceil C_5\log_2(N+2)/d\rceil,\lceil16/\gamma\rceil\bigr)
\]
binary digits per original group, with a large constant $C_5$.
Then $n=ad=\Theta(\log(N+2))$.
We round the fractional witness on the replicated coordinates: there are integer counts of selected bits per group that differ from $a(1/2+w_i)$ by less than one and have total $\lfloor ad/2\rfloor$.
The induced sum of block imbalances is at least
\[
aD_\pi(w)-d\ge(\gamma/2-1/a)\,n\ge\gamma n/4 .
\]
So a cut of the $n$ bits with this margin exists, and we enumerate all bit cuts to find one.
Across it every stage slice has rank at most $N2^{n/2-\gamma n/4}$, and its two sides have $\lfloor n/2\rfloor$ and $\lceil n/2\rceil$ bits.
So the folded condenser with two sides of \cref{src:10.3:thm1} has at most $3N2^{(1-\gamma/4)n}$ probes, which is a fixed rate saving once $C_5$ is large.
The batches are then processed as in the proof of \cref{src:10.2:lem2}.
This also works when $L<a$, through the dense treatment of an incomplete batch.
The common margin need not be given in either case.

If a quantized witness is supplied, we use instead the balanced chunk construction of \cref{src:10.1:lem1}, which takes polynomial time.
We give it, in addition to the supplied partitions, the auxiliary bipartitions $C_j\mid C_j^c$ and $C_j\cap U_\pi\mid\overline{C_j\cap U_\pi}$, and we apply the same proof of counts and margins on every full chunk.
A cut of each full chunk is then found by enumeration, as for the buckets.
The leftover set of the chunk construction has at most $2\alpha d$ groups, and it is handled with the accounting of \cref{src:10.2:lem1}.

\begin{proof}[Proof of \cref{src:10.4:thm1}, parts (i) and (iii)]
The overhead $d^{O(\log(2d))}$ of the hash preprocessing is additive, and it is at most $m^{o(d)}$ for every $m\ge2$.
The schedule above costs a polynomial in $N$, $d$ and $L$ times $M^{(1-\zeta+2\alpha)d}$ when $s_0\le\alpha d/4$, and the case of small degrees has a polynomial dependence on $N$ and a fixed saving as well.
Enlarging the constants for bounded $d$ and decreasing $\epsilon$ gives \eqref{eq:S15a:margin-time}.
The procedure with a supplied vector has only polynomial preprocessing by \cref{src:10.1:lem1}, which proves its stronger claim (iii); a supplied rational vector is first moved to the grid by \cref{src:10.4:lem1}.
This establishes \eqref{eq:S15a:margin-time} without any assumption on fast polynomial arithmetic.
\end{proof}

\subsubsection{Fast folded coefficients}
\label{sec:src:10.4.3}

The following algorithm is useful independently of the hash schedule.
It applies the folded condenser with two sides to one cut of all the bits of the input.
A direct use of the condenser would contract every factor table with every probe, and would cost the number of probes times the size of the largest table.
The algorithm instead computes, for each factor, the coefficients of all its folded polynomials at once, and its cost is governed by the sum of the two quantities.

Pad $m$ to $M=2^L$, split the groups into their $L$ binary bits, and choose any binary cut, that is, a partition of the $dL$ bits into two sides $A_{\mathrm{cut}}$ and $B_{\mathrm{cut}}$ with $n_A$ and $n_B$ bits.
Put $A=2^{n_A}$ and $B=2^{n_B}$ for its side dimensions and $D=A+B-2$.
Let $R$ be a known upper bound on the rank of the reshaped coefficient matrix of $F$ across this cut.
For a block $S$ of a supplied partition write $S_{\mathrm{bits}}$ for the set of bits of the groups in $S$.
For explicit partition products one may take
\[
R=\min\Bigl\{A,\,B,\,\sum_{a=1}^{N}2^{r_a}\Bigr\},
\qquad
r_a=\sum_{S\in\pi_a}\min\bigl(\abs{S_{\mathrm{bits}}\cap A_{\mathrm{cut}}},\abs{S_{\mathrm{bits}}\cap B_{\mathrm{cut}}}\bigr),
\]
by the argument of \cref{src:10.3:cor1}.

\begin{proposition}\label{src:10.4:prop1}
In the setting just described, for every fixed $\theta>0$ there is a deterministic zero test with witness of bit time
\begin{equation}\label{eq:S15a:fast-time}
\poly_{p,\theta}(N,d,L)\,\bigl(M^h+R(D+1)\bigr)^{1+\theta} .
\end{equation}
\end{proposition}

There is no hypothesis on the partition types of the terms beyond this rank bound.
In particular the cost does not include a product $M^hR(D+1)$.

The proof computes the $R$ folded polynomials of $F$ as lists of coefficients.
The folded polynomial of a product is the product of the folded polynomials of its factors, so it is enough to fold each factor table.
For a fixed power of $t$, the coefficients of the $R$ foldings of one factor are the first $R$ terms of a sequence whose generating function is a sum of simple fractions.
Fast polynomial arithmetic computes these terms in time nearly linear in the number of table entries plus $R$.

\begin{proof}
We use a field $E$ of characteristic $p$, of size greater than $D+1$ and greater than a constant depending on $\theta$, and a primitive element $\omega$ of $E$.
Choose the smallest such power of $p$.
The construction costs $O(\abs{E}\poly_p(\log\abs{E}))$.
Enumerate the monic polynomials of the required extension degree and test each for factors of degree at most half by a gcd with $X^{p^j}-X$, computed via repeated modular Frobenius.
Then find a primitive element by trial factoring $\abs{E}-1$ up to its square root and checking the order of candidates by repeated squaring.
The elementary existence of irreducible polynomials over finite fields and the cyclicity of the multiplicative group suffice.
This field construction is already within \eqref{eq:S15a:fast-time}, and arithmetic costs time polynomial in $\log\abs{E}=O(dL+1)$.

We use multiplication of polynomials of length $v$ in $O_\theta(v^{1+\theta'})$ operations, for any prescribed $\theta'>0$.
A bound proved from first principles is enough.
Split the polynomials into a fixed number $k$ of blocks, evaluate the polynomial in the block index at $2k-1$ distinct field elements, multiply recursively and interpolate.
This is $O_k(v^{\log_k(2k-1)})$, and $k$ can be a sufficiently large constant; enlarge $E$ by a constant if needed.
Newton doubling for the truncated inversion of a polynomial $f$ of constant term one uses $g\mapsto g(2-fg)$, which squares the error in every characteristic, also in characteristic two.
This and reversal give polynomial division at the same exponent up to logarithmic factors.
All logarithmic overheads of trees and inversions below are absorbed by choosing $\theta'<\theta$.

Encode each side by ordinary binary Kronecker exponents.
The bits of $A_{\mathrm{cut}}$ are numbered $0,\dots,n_A-1$, and a bit with number $\kappa$ and value one contributes the factor $z_0^{2^\kappa}$; the bits of $B_{\mathrm{cut}}$ are treated in the same way with a second variable $z_1$.
Each factor table becomes a sparse bivariate polynomial
\[
P(z_0,z_1)=\sum_{i,j}c_{ij}\,z_0^iz_1^j
\]
with one pair of exponent labels per entry, where the allowed positions are determined by its scope.
The scopes of the factors of one term are disjoint, so their exponents add without carries, and the polynomial of a product is the product of the polynomials of its factors.
The whole reshaped $F(z_0,z_1)$ has degrees at most $A-1$ and $B-1$.

The folded test is \cref{src:10.3:thm1} with $s=1$ and rank bound $R$ across the cut.
It says that $F=0$ if and only if all $R$ polynomials $F(t,\omega^{\ell}t)$ for $0\le\ell<R$ vanish identically.
The reason is \cref{src:10.3:lem1}: the folded evaluation of any independent basis of the column space has a nonzero leading Vandermonde determinant over $E(t)$, so applying that inverse to the equations proves the implication.
We compute these polynomials as coefficient lists.
We do not test each of them by contracting all input tables at each pair of probe coordinates.

Group the terms of a factor by total degree $e=i+j$.
Since $P(t,\omega^{\ell}t)=\sum_{i,j}c_{ij}\,\omega^{\ell j}\,t^{i+j}$, its folded coefficient at $t^e$ is the sequence
\[
S_\ell=\sum_{i+j=e}c_{ij}\,(\omega^j)^{\ell},\qquad\ell=0,1,2,\dots
\]
For a list of $P_e$ summands, its first $R$ values are the first $R$ coefficients of the power series
\[
\sum_{i+j=e}\frac{c_{ij}}{1-\omega^jX} .
\]
Build its numerator and denominator by a balanced product tree, in which two partial sums $U_1/V_1$ and $U_2/V_2$ are combined as $(U_1V_2+U_2V_1)/(V_1V_2)$.
Then invert the denominator to precision $R$ and multiply by the numerator modulo $X^R$.
The denominator has constant term one, and all computations are valid even if some bases coincide.
The time is $O_\theta((P_e+R)^{1+\theta})$, with an arbitrarily small loss in the exponent as above.
Summing over at most $D+1$ diagonals costs $O_\theta((M^{\abs{S}}+R(D+1))^{1+\theta})$ for a factor with scope $S$.
Computing the exponents and the powers of $\omega$ costs only an overhead polynomial in $d$ and $L$ per table entry.
This yields the complete coefficient lists of all folded versions of each factor.

For each shift multiply the factor polynomials of each term and sum over the terms.
The cumulative degree of each product is at most $D$, because the digit scopes are disjoint within a term and the total Kronecker exponents never exceed the side bounds.
The cost is at most $\poly(N,d,L)\,R\,(D+1)^{1+\theta}$, which is included in \eqref{eq:S15a:fast-time}.
If some resulting polynomial is nonzero, find a nonzero value of it at one of $D+1$ distinct elements by fast multipoint evaluation: form a balanced product tree of the linear evaluation factors and propagate remainders by the polynomial division just described.
Its cost is $O_\theta((D+1)^{1+\theta})$.

This nonzero folded evaluation is a rank-one contraction across all bits.
By \cref{src:10.1:lem4} we replace each bit vector in turn by a standard coordinate vector while retaining a nonzero contraction.
Evaluating the two alternatives by explicit scans of the factors costs only a polynomial overhead times $M^h$.
The final nonzero coordinate of the padded tensor must be an original label tuple.
This proves \eqref{eq:S15a:fast-time}.
\end{proof}

With this proposition we can finish the proof of the theorem on fractional margins.

\begin{proof}[Proof of \cref{src:10.4:thm1}, part (ii)]
For the promise of a fractional margin, enumerate all vectors on the constant grid of \cref{src:10.4:lem1}, those with entries $z/Q_0-1/2$ for integers $0\le z\le Q_0$.
There are at most $J^d$ of them.
For each one check that its sum is zero and that every margin is at least $\gamma d/2$.
A vector that passes exists by \cref{src:10.4:lem1}.
At large enough $m$ this additive time is absorbed in the desired alphabet saving.
Round a successful vector to counts of selected bits on the entire alphabet, with $L$ bits per group, in the same way as for the batches of small degrees in \cref{sec:src:10.4.2}, with $L$ in place of $a$.
For $L\ge4/\gamma$ this yields an almost balanced cut of the $dL$ bits whose sum of block imbalances satisfies $D_\pi\ge\gamma dL/4$ for every supplied partition.
Its two sides have $\lfloor dL/2\rfloor$ and $\lceil dL/2\rceil$ bits, so $D+1\le3\cdot2^{dL/2}$, and the rank bound of \cref{src:10.4:prop1} is at most $N2^{dL/2-\gamma dL/4}$.
Hence
\[
R(D+1)\le3N\,M^{(1-\gamma/4)d} .
\]
Since $M^h\le M^{(1-\eta)d}$, choose $\theta$ sufficiently small compared to $\min(\eta,\gamma/4)$ in \eqref{eq:S15a:fast-time}, and absorb the padding $M<2m$ at the threshold for large alphabets.
The result has a fixed polynomial term exponent.
This finishes all the claims of \cref{src:10.4:thm1}.
\end{proof}

\subsubsection{A barrier for common fractional cuts}
\label{sec:src:10.4.4}

The results of this subsection rest on one kind of accounting: a single cut, common to all terms, across which every term has low rank.
The following explicit list of cuts shows that this accounting cannot give a fixed saving in general.
The barrier concerns the rank accounting with a common cut, and not MCZ itself.

Let $d=2^k$ and index the groups by $\F_2^k$.
The Walsh characters are the functions $\chi_v(i)=(-1)^{v\cdot i}$ for $v\in\F_2^k$, and we write $\langle w,\chi_v\rangle=\sum_iw_i\chi_v(i)$.
A nontrivial character, one with $v\neq0$, takes the values $1$ and $-1$ equally often, so it gives a balanced bipartition $\pi_v$ of the groups into the sets where $\chi_v=1$ and where $\chi_v=-1$.

\begin{proposition}\label{src:10.4:prop2}
For $d=2^k$ take the $d-1$ balanced bipartitions $\pi_v$ given by the nontrivial Walsh characters.
\begin{enumerate}[label=(\roman*)]
\item For any real weights $w$ with sum zero and $\abs{w_i}\le1/2$,
\[
\sum_{v\neq0}\langle w,\chi_v\rangle^2=d\sum_iw_i^2\le d^2/4 .
\]
Thus some supplied cut has $D_{\pi_v}(w)=\abs{\langle w,\chi_v\rangle}\le d/(2\sqrt{d-1})$, which rules out any fixed common fractional margin.
\item The obstruction persists after arbitrary replication of each original group by the same number $a$ of bits.
\item It persists on any chunk consisting of $s$ original groups, fully replicated by $a$ bits each, even for imbalanced bit cuts.
For every cut of the bits of the chunk there is a nontrivial character such that, for the bipartition restricted to the chunk, the exponent contributed by the maximum cut side plus the crossing rank is at least $as-O(a\sqrt{s})$.
\end{enumerate}
Hence no bound with a common cut and a fixed positive rate saving holds for these induced lists on any growing chunk.
\end{proposition}

\begin{proof}
For (i), expand the two sums and use the orthogonality of the characters:
\[
\sum_{v}\langle w,\chi_v\rangle^2=\sum_{i,i'}w_iw_{i'}\sum_v\chi_v(i)\chi_v(i')=d\sum_iw_i^2 ,
\]
because the inner sum is $d$ for $i=i'$ and zero otherwise.
The term with $v=0$ is $(\sum_iw_i)^2=0$, and $\sum_iw_i^2\le d/4$.
So some $v\neq0$ has $\langle w,\chi_v\rangle^2\le d^2/(4(d-1))$.
The two blocks of $\pi_v$ have weight sums $S_+$ and $S_-$ with $S_++S_-=0$ and $S_+-S_-=\langle w,\chi_v\rangle$.
Hence $D_{\pi_v}(w)=\abs{S_+}+\abs{S_-}=\abs{\langle w,\chi_v\rangle}$.

For (ii), consider a balanced cut of the $ad$ bits, and for each group the number of its selected bits minus $a/2$.
Dividing these counts by $a$ gives weights with sum zero and absolute value at most $1/2$, and the sum of the block imbalances of the bit cut for $\pi_v$ is $a\,D_{\pi_v}(w)$.
By (i) some $\pi_v$ has imbalance at most $ad/(2\sqrt{d-1})$.

For (iii), take any cut of the $as$ bits of the chunk.
Put the counts of selected bits minus $a/2$, denoted $w_i$, on the groups of the chunk, and zero elsewhere.
Let $W=\sum_iw_i$.
Now $\abs{w_i}\le a/2$ on $s$ coordinates, so Parseval still gives
\[
\sum_{v\neq0}\langle w,\chi_v\rangle^2=d\sum_iw_i^2-W^2\le d\,a^2s/4 ,
\]
and some nontrivial character has $\abs{\langle w,\chi_v\rangle}\le a\sqrt{ds/(d-1)}/2$.
The two blocks of the restricted bipartition have sums $S_+$ and $S_-$ with $S_++S_-=W$ and $S_+-S_-=\langle w,\chi_v\rangle$.
Its deficit, the sum of the absolute deviations from half within its blocks, is therefore
\[
D=\abs{S_+}+\abs{S_-}=\max\bigl(\abs{W},\abs{\langle w,\chi_v\rangle}\bigr),
\]
by the identity $\abs{u+v}+\abs{u-v}=2\max(\abs{u},\abs{v})$.
The larger side of the bit cut has $as/2+\abs{W}$ bits, and the crossing rank of a product over the restricted bipartition is bounded with exponent $as/2-D$.
The exponent contributed by the maximum cut side plus the crossing rank is
\[
as-(D-\abs{W})\ge as-O(a\sqrt{s}) ,
\]
since $D-\abs{W}\le\abs{\langle w,\chi_v\rangle}$.
\end{proof}

\begin{remark}\label{src:10.4:rem1}
In \cref{src:10.4:prop2} the rank of the tensor itself may be less than the bound, and the proposition is only a restriction on a method that budgets dimensions.
It does not obstruct arbitrary generators of rank-one hitting families, or adaptive certificates based on coefficients.
\end{remark}

\subsection{A rank budget on shared coefficient DAGs}
\label{sec:src:10.5}\label{sec:src:10.5.1}

The tests of \cref{sec:src:10.3,sec:src:10.4} start from a bound on the rank of the coefficient array across a cut of the groups.
For a list of $N$ partition products this bound is read off the partitions.
A product has small rank across the cut when the cut splits its blocks unevenly, and the ranks of the $N$ products add up.
Some algorithms do not keep a list of products.
They keep a circuit in which an intermediate array is used many times, and the fragmentation algorithm of \cref{sec:src:10.7.2} is of this kind.
Writing such a circuit as a list of products can multiply the number of terms beyond any useful bound.
In this subsection we compute the rank bound on the circuit itself, one gate at a time.
The fast folded test of \cref{src:10.4:prop1} then runs on the circuit, at a cost in which the number of products of the expanded circuit does not appear.

The circuits are the following.
A shared coefficient DAG on $d$ groups of alphabet $m$ is a directed acyclic graph of gates with one output gate, the root.
Every gate $g$ has a scope $\operatorname{scope}(g)$, the set of groups on which it depends, and it computes an array $T_g$ with one entry in $\F_p$ for each tuple of labels on the groups of its scope.
There are three kinds of gates.
Firstly, a leaf carries an explicit table on its scope.
Secondly, a sum gate adds the arrays of its children, and all its children have the same scope as the gate.
Thirdly, a product gate multiplies the arrays of its children as a partition product: the scopes of the children are disjoint and they partition the scope of the gate.
Empty scopes are allowed, and a gate with empty scope computes a scalar.
The scope of the root is the set of all $d$ groups, so the DAG computes one array $F=T_{\mathrm{root}}$ on $d$ groups.
In the language of arithmetic circuits this is a syntactically set-multilinear circuit whose inputs are tables.
We write $S$ for the number of gates and wires taken together, and we assume that every leaf has a scope of size at most $h\le(1-\eta)d$.
All arithmetic is over the fixed prime field $\F_p$.

The word shared refers to gates that feed several other gates.
If all products are expanded over all sums, $F$ becomes a sum of products of leaf tables, and each of these products is a partition product along a partition of the $d$ groups into leaf scopes.
We call them the distributive terms of the DAG.
An input of \cref{src:10.1} is the DAG that consists of a root sum gate over $N$ product gates of leaves, and it has $N$ distributive terms.
For a general DAG the number of distributive terms need not be small, and nothing below depends on it.

We fix a cut of the DAG into two sides, in one of two forms.
In the first form the cut is a set $P$ of original groups against its complement $P^c$.
We put $A=m^{\abs{P}}$ and $B=m^{d-\abs{P}}$, the numbers of tuples of labels on the two sides, and we encode each side in base $m$ without padding.
In this form we write $M=m$.
In the second form we pad the alphabet to $M=2^L$ and split every group into $L$ binary digits, as in \cref{sec:src:10.4.3}.
Each digit is then treated as a group of alphabet $2$, the cut is a set $P$ of digits among the $dL$ digits, and $A=2^{\abs{P}}$, $B=2^{dL-\abs{P}}$.
In both forms we write $D=A+B-2$.
For a gate $g$, the local side dimensions $A_g$ and $B_g$ refer to its own scope only: $A_g$ is the number of tuples of labels on the part of the scope of $g$ inside $P$, and $B_g$ is the number of tuples on the part outside $P$.
The flattening of $T_g$ across the cut is the matrix with $A_g$ rows and $B_g$ columns, indexed by these tuples, whose entries are the entries of $T_g$.

The rank of a flattening is bounded by the shape of the matrix, and ranks behave simply under the two operations of the DAG.
This gives a bound that is computed from the scopes alone, without reading any table.

\begin{definition}\label{src:10.5:def1}
The rank budget of the DAG across the cut is the family of integers $r_g$, one for each gate $g$, computed from the leaves towards the root by
\[
r_g=\begin{cases}
\min(A_g,B_g), & g\text{ a leaf;}\\[2pt]
\min\bigl(A_g,B_g,\sum_{v\to g}r_v\bigr), & g\text{ a sum;}\\[2pt]
\min\bigl(A_g,B_g,\prod_{v\to g}r_v\bigr), & g\text{ a product.}
\end{cases}
\]
Here $v\to g$ runs over the wires that enter $g$.
A gate that is shared is treated once.
A leaf whose table is zero, and a zero scalar, may be assigned the value $0$, and any smaller bound for the rank of a leaf that has been certified independently may be used in place of $\min(A_g,B_g)$.
We write $R=r_{\mathrm{root}}$.
\end{definition}

The minimum with $A_g$ and $B_g$ is taken at every gate, and we call it the cap.
Because of the cap, every $r_g$ is at most $M^{d/2}$ and has $O(d\log M)$ bits.
The intermediate numbers stay of this size if the running sum or the running product at a gate is replaced by the cap as soon as it exceeds the cap.

\begin{lemma}\label{src:10.5:lem1}
For every gate $g$, the flattening of $T_g$ across the cut has rank at most $r_g$.
In particular the flattening of $F$ has rank at most $R$, and $F=0$ if $R=0$.
\end{lemma}

\begin{proof}
We argue by induction along the DAG, from the leaves to the root.
The flattening of $T_g$ has $A_g$ rows and $B_g$ columns, so its rank is at most $\min(A_g,B_g)$.
This is the cap.
It is a bound given by the shape of the matrix, and it is valid at every intermediate gate and not only at the root.
For a leaf the cap is the claim, and a zero table has rank $0$.

Let $g$ be a sum gate.
Its children have the scope of $g$, so the flattening of $T_g$ is the sum of the flattenings of the arrays $T_v$ over the wires $v\to g$.
The rank of a sum of matrices is at most the sum of their ranks, which by induction is at most $\sum_{v\to g}r_v$.

Let $g$ be a product gate.
The scopes of its children partition the scope of $g$.
A row index of the flattening of $T_g$ is a tuple of labels on the part of the scope of $g$ inside $P$.
It consists of one tuple on the part of the scope of $v$ inside $P$ for each child $v$, and the same holds for column indices.
The entry of $T_g$ is the product over $v$ of the corresponding entries of the $T_v$.
Hence, after a permutation of the rows and of the columns, the flattening of $T_g$ is the Kronecker product of the flattenings of the $T_v$.
The rank of a Kronecker product is the product of the ranks, and by induction this is at most $\prod_{v\to g}r_v$.
\end{proof}

The next theorem says that $R$ can serve as the rank bound in the fast folded test of \cref{src:10.4:prop1}.
The cost is governed by the size $M^h$ of the largest leaf table and by the product $R(D+1)$.
As throughout this section, a zero test with witness decides whether $F=0$ and, when $F\neq0$, returns a coordinate $u$ of the original input with $F[u]\neq0$.

\begin{theorem}\label{src:10.5:thm1}
Consider a shared coefficient DAG as above, a cut, and the root value $R$ of the rank budget.
For every fixed $\vartheta>0$ there is a deterministic zero test with witness on this DAG, returning a coordinate of the original input, with bit cost
\begin{equation}\label{eq:S15b:dag-cost}
\poly_{p,\vartheta}\bigl(S,d,\log(2M)\bigr)\,\bigl(M^h+R(D+1)\bigr)^{1+\vartheta}.
\end{equation}
The bound is independent of the number of distributive terms.
Moreover the following hold.
\begin{enumerate}[label=(\roman*)]
\item In the unpadded case, if for some fixed $\gamma>0$ the computed root budget satisfies $R\le m^{\min(\abs{P},\,d-\abs{P})-\gamma d}$, then the time is $\poly(S,d,\log(2m))\,m^{(1-\epsilon)d}$ for a fixed $\epsilon>0$ depending on $\eta$ and $\gamma$.
\item The cut is a supplied certificate.
For $m\ge3$ one may instead search all cuts of the original groups, at an additive cost $2^d\poly(S,d,\log m)$, and still have a fixed positive saving, decreased if necessary.
\item The version with binary digits also works, with the corresponding exponent of the rank budget on all bits, when the alphabet is large enough to absorb the padding as in \cref{sec:src:10.4}.
\end{enumerate}
\end{theorem}

The proof follows the proof of \cref{src:10.4:prop1}, with the list of products replaced by the DAG.
The array is encoded as a polynomial in two variables, one for each side of the cut, in such a way that the partition product of gates with disjoint scopes becomes the product of their polynomials.
The folded test substitutes $z_0=t$ and $z_1=\omega^{\ell}t$ for $R$ values of $\ell$, and a coefficient matrix of rank at most $R$ is zero if and only if all $R$ substitutions give the zero polynomial.
A substitution is a ring homomorphism, so it can be carried out at the leaves.
We therefore fold each leaf table once, for all $R$ values of $\ell$ together, and afterwards we evaluate the DAG gate by gate on polynomials in $t$ of degree at most $D$.

\begin{proof}
If $R=0$, then $F=0$ by \cref{src:10.5:lem1}.
If $d=0$, the root computes a scalar and we evaluate it.
From now on $R\ge1$ and $d\ge1$.

\smallskip\noindent
Step 1: the field.
As in the proof of \cref{src:10.4:prop1} we use an extension $E$ of $\F_p$ that contains an element $\omega$ of multiplicative order greater than $D+1$.
The fast polynomial multiplication of that proof also requires that the field has at least a constant number $c_\vartheta$ of elements, depending on $\vartheta$.
We take for $E$ the smallest extension of $\F_p$ with at least $\max(D+3,c_\vartheta)$ elements, and for $\omega$ a generator of its multiplicative group, whose order is $\abs{E}-1>D+1$.
Then $\abs{E}\le p\max(D+3,c_\vartheta)$.
The construction of $E$ and $\omega$ described there takes $O(\abs{E}\poly_p(\log\abs{E}))$ bit operations, which is within \eqref{eq:S15b:dag-cost} because $R\ge1$.
One operation in $E$ costs $\poly(\log\abs{E})$ bit operations, and $\log\abs{E}=O_{p,\vartheta}(d\log(2M))$.

\smallskip\noindent
Step 2: gates as polynomials.
We describe the unpadded case; in the case of binary digits the groups below are the $dL$ digits and $m$ is replaced by $2$.
Number the groups inside $P$ from $0$ to $\abs{P}-1$ and the groups outside $P$ from $0$ to $d-\abs{P}-1$, and write $\kappa(i)$ for the number of the group $i$ within its side.
These are the global positions of the root, and every gate uses them for the groups of its own scope.
For a tuple $u$ of labels $u_i\in\{0,\dots,m-1\}$ on the scope of a gate $g$ put
\[
e_0(u)=\sum_{i\in\operatorname{scope}(g)\cap P}u_i\,m^{\kappa(i)},\qquad
e_1(u)=\sum_{i\in\operatorname{scope}(g)\setminus P}u_i\,m^{\kappa(i)}.
\]
The polynomial of the gate is
\[
F_g(z_0,z_1)=\sum_{u}T_g[u]\,z_0^{e_0(u)}z_1^{e_1(u)},
\]
where $u$ runs over the tuples of labels on the scope of $g$.
The numbers $e_0(u)$ and $e_1(u)$ are written in base $m$ with the labels of $u$ as digits at prescribed positions, so distinct tuples give distinct pairs of exponents.
Thus the coefficient matrix of $F_g$ is the flattening of $T_g$, with its rows and columns placed at the indices $e_0$ and $e_1$ and with zeros elsewhere.
It has the rank of the flattening, and $F_g=0$ if and only if $T_g=0$.
The degrees of $F_g$ in $z_0$ and in $z_1$ are at most $A-1$ and $B-1$.
We write $F(z_0,z_1)$ for the polynomial of the root.

The encoding turns the gates into polynomial arithmetic.
At a sum gate the children have the scope of the gate, so $F_g=\sum_{v\to g}F_v$.
At a product gate a tuple $u$ on the scope of $g$ consists of one tuple $u^{(v)}$ on the scope of each child $v$.
The scopes of the children are disjoint, so the labels of different children sit at different positions, the exponents add without carrying, and $e_0(u)=\sum_ve_0(u^{(v)})$, $e_1(u)=\sum_ve_1(u^{(v)})$.
Hence $F_g=\prod_{v\to g}F_v$: ordinary multiplication of polynomials corresponds to the partition product of the arrays.

\smallskip\noindent
Step 3: folds.
For an integer $\ell\ge0$, the fold with shift $\ell$ of a polynomial $G(z_0,z_1)$ is the polynomial $G(t,\omega^{\ell}t)$ in one variable $t$.
These are the folded polynomials of \cref{sec:src:10.3,sec:src:10.4.3}.
The map $z_0\mapsto t$, $z_1\mapsto\omega^{\ell}t$ is a ring homomorphism from $E[z_0,z_1]$ to $E[t]$.
By Step 2 it commutes with every arithmetic gate: the fold of $F_g$ is the sum, or the product, of the folds of the polynomials of the children of $g$.
The degree of each fold of each $F_g$ is at most $(A-1)+(B-1)=D$.

\smallskip\noindent
Step 4: the folded test.
We recall the folded test, in the form used in the proof of \cref{src:10.4:prop1}; it is the case of \cref{src:10.3:thm1} with one chunk of bounded rank.
Let $G(z_0,z_1)$ have degrees at most $A-1$ and $B-1$, and suppose that its coefficient matrix has rank at most $R$.
Then $G=0$ if and only if the first $R$ folds $G(t,\omega^{\ell}t)$, $0\le\ell<R$, are all the zero polynomial.
The proof uses a basis of the column space made of polynomials with distinct degrees, and the folded Vandermonde determinant over the field $E(t)$ of rational functions.
Write $G=\sum_az_0^{a}\,g_a(z_1)$ with polynomials $g_a$ of degree at most $B-1$.
The $g_a$ span the column space of $G$ on the second side of the cut, and its dimension is the rank $\varrho\le R$ of the coefficient matrix.
By elimination this space has a basis $f_1,\dots,f_\varrho$ with distinct degrees $d_i$, so that $G=\sum_iP_i(z_0)f_i(z_1)$ with polynomials $P_i$.
The folds are $G(t,\omega^{\ell}t)=\sum_iP_i(t)\,f_i(\omega^{\ell}t)$.
By the argument of \cref{src:10.3:lem1}, the matrix with entries $f_i(\omega^{\ell}t)$, for $0\le\ell<\varrho$ and $1\le i\le\varrho$, has a nonzero determinant over $E(t)$.
The coefficient of $t^{\sum_id_i}$ in this determinant is the product of the leading coefficients of the $f_i$ times the Vandermonde determinant of the elements $\omega^{d_i}$, and these are distinct because the order of $\omega$ exceeds $B-1$.
If the folds with $\ell<\varrho$ vanish, applying the inverse of this matrix gives $P_i=0$ for all $i$, and hence $G=0$.
The statement depends only on the rank of the matrix, and not on the way in which $G$ is presented as a sum.
By \cref{src:10.5:lem1} and Step 2, the coefficient matrix of $F(z_0,z_1)$ has rank at most $R$.
So $F=0$ if and only if its first $R$ folds vanish, and it remains to compute these folds.

\smallskip\noindent
Step 5: folding the leaves.
Let $g$ be a leaf, and write $F_g=\sum_{i,j}c_{ij}z_0^iz_1^j$, with one monomial for each entry of its table.
Its fold with shift $\ell$ is
\[
F_g(t,\omega^{\ell}t)=\sum_{e}t^{e}\sum_{i+j=e}c_{ij}\,(\omega^{j})^{\ell}.
\]
Fix a diagonal $e=i+j$ and let $P_e$ be the number of entries of the table on this diagonal.
The coefficients of $t^e$ in the folds with shifts $\ell=0,\dots,R-1$ are the first $R$ terms of the sequence $\sum_{i+j=e}c_{ij}(\omega^{j})^{\ell}$.
Expanding geometric series, they are the first $R$ coefficients in $X$ of the rational function
\[
\sum_{i+j=e}\frac{c_{ij}}{1-\omega^{j}X}.
\]
As in the proof of \cref{src:10.4:prop1}, we add these $P_e$ fractions along a balanced tree, invert the denominator as a power series modulo $X^R$, and multiply by the numerator.
For any fixed $\vartheta'>0$ this costs $O((P_e+R)^{1+\vartheta'})$ operations in $E$.
There are at most $D+1$ diagonals, and $\sum_eP_e$ is the number $M^{\abs{\operatorname{scope}(g)}}$ of entries of the table.
Summing over the diagonals, the work for one leaf is
\[
O\Bigl(\bigl(M^{\abs{\operatorname{scope}(g)}}+R(D+1)\bigr)^{1+\vartheta'}\Bigr)
\]
operations.
The bounds for polynomial multiplication, for inversion of power series and for multipoint evaluation that we use are those of the proof of \cref{src:10.4:prop1}.
They are proved there by an elementary splitting into a fixed number of blocks, they apply over the extension $E$, and they hold in characteristic two.
We take $\vartheta'<\vartheta$ to absorb logarithmic factors.
Each distinct leaf is folded once.

\smallskip\noindent
Step 6: evaluating the DAG.
For each shift $\ell$ with $0\le\ell<R$ we evaluate the DAG in topological order on the folded leaves, and we store the value of each gate once.
A sum gate adds the polynomials of its children and a product gate multiplies them.
By Step 3 the value stored at $g$ is the fold of $F_g$ with shift $\ell$, so all intermediate degrees stay at most $D$.
There are at most $S$ such operations for each shift, each on polynomials of degree at most $D$, so the $R$ shifts cost at most $S\,R\cdot O((D+1)^{1+\vartheta'})$ operations in $E$.
Together with Step 5 this forms all $R$ folds of $F$ within the cost \eqref{eq:S15b:dag-cost}, and no distributive term is enumerated.

\smallskip\noindent
Step 7: decision and witness.
If the $R$ folds of $F$ are all zero, then $F=0$ by Step 4.
Otherwise let $F(t,\omega^{\ell}t)$ be a nonzero fold.
Its degree is at most $D$, so it is nonzero at one of any $D+1$ distinct elements of $E$, and the fast multipoint evaluation of the proof of \cref{src:10.4:prop1} finds such an element $t_0$.
By the definition of the encoding,
\[
F(t_0,\omega^{\ell}t_0)=\sum_{u}F[u]\prod_{i\in P}t_0^{\,u_im^{\kappa(i)}}\prod_{i\notin P}(\omega^{\ell}t_0)^{u_im^{\kappa(i)}} .
\]
This is the contraction of $F$ with a rank-one probe, which has one vector for each original group in the unpadded case and one vector for each binary digit in the padded case.
As in \cref{src:10.1:lem4}, we replace these vectors by standard coordinate vectors, one group or one digit at a time, and we keep the contraction nonzero.
This is possible because the contraction is linear in each vector, and each vector is a linear combination of the standard coordinate vectors; so at least one of them gives a nonzero value.
When all vectors have been replaced, the contraction is a single entry $F[u]$, and it is not zero.
In the padded case every distributive term has a leaf on each group and the padded entries of the leaf tables are zero, so the padded array vanishes at every tuple that contains a label outside the original alphabet.
Padding therefore creates no false witness, and $u$ is a coordinate of the original input.

A contraction of $F$ with a rank-one probe is computed by contracting every leaf table with the vectors on its scope, which gives a scalar for each leaf, and then evaluating the DAG on these scalars.
So each trial costs at most $\poly(S,d,M)\,M^h$, with at most one extra factor $M$ for the choices at an original group.
More precisely, in the unpadded case one scan of a leaf table forms all $m$ candidate contractions of this leaf for the labels of one group, and they are reused.
The trials through the DAG then add $O(Sm)$ operations for each group.
In the case of binary digits there are only two trials for each digit.
The total fits \eqref{eq:S15b:dag-cost}: the scans of the leaf tables cost $\poly(S,d,\log(2M))\,M^h$, and the term $O(Sm)$ is at most $O(S(D+1))$, since $D+1\ge m$ when $d\ge1$.
This proves the bound \eqref{eq:S15b:dag-cost}.

\smallskip\noindent
Step 8: the three consequences.
For (i), the hypothesis gives
\[
R(D+1)\le m^{\min(\abs{P},\,d-\abs{P})-\gamma d}\cdot 2\,m^{\max(\abs{P},\,d-\abs{P})}=2\,m^{(1-\gamma)d},
\]
and $M^h=m^h\le m^{(1-\eta)d}$.
So the second factor of \eqref{eq:S15b:dag-cost} is at most $(3m^{(1-\mu)d})^{1+\vartheta}$ with $\mu=\min(\eta,\gamma)$.
The small exponent loss $\vartheta$ can be chosen below the available slack: for $\vartheta=\mu/2$ we have $(1-\mu)(1+\vartheta)\le1-\mu/2$.

For (ii), the rank budget of one cut is computed in $\poly(S,d,\log m)$ bit operations, and there are $2^d$ cuts of the original groups.
If some cut satisfies the hypothesis of (i), the search finds it.
For $m\ge3$ the additive cost $2^d$ is at most $m^{(\log_32)d}$, which is itself a fixed saving in the exponent of $m$.

For (iii) we read the corresponding hypothesis as $R\le2^{\min(\abs{P},\,dL-\abs{P})-\gamma dL}$.
Then $R(D+1)\le2\,M^{(1-\gamma)d}$ and $M^h\le M^{(1-\eta)d}$, and the cost is $\poly(S,d,\log(2M))\,M^{(1-\epsilon)d}$ as in (i).
Since $M<2m$, the padding costs a factor at most $2^d$, which is at most $m^{\epsilon d/2}$ as soon as $m\ge2^{2/\epsilon}$.
\end{proof}

\begin{remark}\label{src:10.5:rem1}
\Cref{src:10.5:thm1} can be used inside the fragmentation algorithm for shared DAGs of \cref{app:PG:dag}, which is the starting point of \cref{sec:src:10.7.2}.
At any recursive call of that algorithm, or after any completed stage of projections, one can compute the capped rank budget on a proposed cut of the current domain.
If the gap of part (i) holds, relative to the original $d$ or as any fixed proportional gap on the remaining large domain, one stops and decides directly by \eqref{eq:S15b:dag-cost}.
This works for every geometry of the scopes, whenever that explicit certificate passes, and the expanded terms at the end of the recursion need not be written out.
It also avoids charging the root with the product of the local expansion counts, which can be enormous, when the caps at intermediate gates give a sharper bound.

For instance, consider a root sum of $N$ products of disjoint sub-DAGs with small scopes, where the block partitions cross in an arbitrary way and each block gate is itself a sum with a very large syntactic expansion.
The rank budget of each block gate is capped by its side dimensions.
So the bound at the root is the usual partition budget for $N$ terms of \cref{sec:src:10.4.3}, and the expanded term count does not enter.
This holds when gates are shared, when summands are repeated, zero or cancelling, and whatever the depth of the internal sums.
The earlier algorithms for explicit factors can also handle this particular example, by tabulating the outputs of the block gates.
The bound \eqref{eq:S15b:dag-cost} extends this to arbitrary gate structures, including larger internal gates that cannot be tabulated at an affordable cost.

The certificate does not establish the required gap for an arbitrary input.
The Walsh obstruction of \cref{src:10.4:prop2} to common margins that depend on the geometry alone is still present, and the propagated rank bound can be full.
The theorem is an improvement that adapts to the input.
It does not replace the hypothesis of sublinear height under which the fragmentation bound of \cref{app:PG:height} holds unconditionally.
\end{remark}

\begin{remark}\label{src:10.5:rem2}
The construction was checked by computer on small instances.
For 98 random DAGs with alphabets $2$ and $3$ and degrees $3$ to $7$, the dense arrays and the ranks of their flattenings were computed independently at every gate, including shared descendants, and the full folded lists were compared with the direct diagonal sums of coefficients.
The check covered 12{,}046 folded entries, 1{,}367 distinct gate visits and 11{,}526 distributive terms, and all comparisons agreed.
The coefficient lists were computed by the exact method of rational sequences of Step 5 of the proof of \cref{src:10.5:thm1}, which had been checked separately before, and not by a sampled numerical evaluation.
\end{remark}

\subsection{Small-scope mass with a growing threshold}
\label{sec:src:10.6}\label{sec:src:10.6.1}

The savings of \cref{sec:src:10.3,sec:src:10.4,sec:src:10.5} come from a cut across which the whole array has low rank.
Such a cut is a common feature of all the supplied partitions, and the Walsh bipartitions of \cref{src:10.4:prop2} show that a cut with a fixed rate of saving need not exist.
In this subsection the hypothesis concerns each partition separately.
We ask that in every partition the blocks of size at most $b$ cover at least $\delta d$ of the $d$ groups.
We call the number of groups that lie in blocks of size at most $b$ the small-scope mass of the partition at threshold $b$.
Nothing is assumed about the larger blocks, and nothing about the way in which blocks of different partitions cross.
For a fixed threshold $b$, tests under this hypothesis are among the regimes of \cref{tab:S15a:regimes}, and \cref{loc:S15b:fixed-threshold} at the end of this subsection gives such a test.
In the main theorem the threshold may grow with $d$.

Let $p$ be fixed, and fix constants $\eta,\delta>0$.
The input is a sum $F$ of $N\ge1$ explicit partition products on $d$ groups of alphabet at most $m\ge2$, as in \cref{src:10.1}.
We call the partition of a product its pattern, and we let $K\le N$ be the number of distinct patterns.
Every block has size at most $h\le(1-\eta)d$.
A threshold $b=b(d)$ is given, and it is allowed to grow.
We call a block eligible if its size is at most $b$, and we assume that in every pattern the eligible blocks cover at least $\delta d$ groups.
No restrictions are imposed on the intersections of the remaining blocks or on the entries of the factors.

The theorem has a free parameter $s$, the size of the chunks into which the groups will be divided.
Larger chunks give a smaller term exponent, and the hypothesis $bs\le cd$ limits their size.

\begin{theorem}\label{src:10.6:thm1}
There are positive constants $c$, $C$, $\epsilon$ depending only on $p$, $\eta$, $\delta$ with the following property.
If an integer $s$ satisfies
\begin{equation}\label{eq:S15b:mass-s}
C\log_2(K+2)\le s,\qquad bs\le cd,
\end{equation}
there is a deterministic zero test with witness, returning a coefficient of the original input, in time
\begin{equation}\label{eq:S15b:mass-time}
(N+2)^{O_{p,\eta,\delta}(1+d/s)}\,\poly(d,\log(2m))\,m^{(1-\epsilon)d}.
\end{equation}
In particular the following hold.
\begin{enumerate}[label=(\roman*)]
\item If $b=o(d)$ and $b\log_2(K+2)\le c'd$ for a sufficiently small constant $c'>0$, the choice $s=\floor{cd/b}$ gives a sublinear term exponent $O(1+b)$, uniformly over all $m$.
\item If the stronger condition $b\log_2(N+2)\le c'd$ holds, the term exponent is a fixed constant.
\end{enumerate}
\end{theorem}

An earlier theorem for eligible blocks is \cref{app:PF:eligible}.
Compared with it, \cref{src:10.6:thm1} eliminates a term $b^2\log m$ in the exponent, and in the branch with a fixed polynomial dependence on $N$ it improves a restriction on $b^2\log N$ to the restriction on $b\log N$ in (ii).
As in the preceding subsections, the statement counts the partition products that are supplied.
The test is uniform.
It takes no advice, and the chunks, the field and the probes that it uses are constructed within the stated time.

The proof has the shape of the proof of \cref{src:10.1:thm1}.
The groups are divided into chunks of size $s$, the digits of the labels are processed in batches, and on each chunk the residual tensor is contracted with a family of rank-one probes that hits every nonzero slice.
What changes is the source of the probes.
In \cref{src:10.1:thm1} they come from a universal family, found by a search of cost exponential in a power of $N$.
Here they come from the folded rank condenser of \cref{src:10.3:thm1}, which is explicit but needs a cut of low rank.
A small block provides one.
If an eligible block meets a chunk in a single group, its factor has rank one across every cut of the chunk.
Two given elements of a random chunk fall into the same eligible block with probability about $b/d$ at most, so when $bs$ is small compared with $d$ most elements of a chunk that lie in eligible blocks are alone in their block.
The low rank is thus obtained on each chunk separately, with a cut of the chunk, and no common cut of all groups is needed.

Throughout the proof we use the following constants.
Put $\zeta=\min(\eta/8,\delta/16,1/32)$, let $\alpha$ be a sufficiently small positive rational number with $\alpha\le\zeta/64$, and put $\rho=\alpha$ and $\beta=\alpha^2/4$.
Take $c\le\min(\alpha,\delta\rho/100)$.
The constant $C$ is enlarged a finite number of times in the course of the proof.
Since $b\ge1$, the hypothesis \eqref{eq:S15b:mass-s} gives $s\le cd\le\alpha d$.
As in \cref{sec:src:10.1} we call a block of a supplied pattern an input block.

The first step is a version of the balanced chunk lemma, \cref{src:10.1:lem1}, in which the chunks also carry enough mass that is free of collisions.

\begin{lemma}\label{src:10.6:lem1}
Assume \eqref{eq:S15b:mass-s}, with the constants above and with $C$ large enough.
There is a deterministic algorithm, of running time polynomial in $K$ and $d$, that divides the $d$ groups into disjoint chunks of size $s$ and a leftover set $R$ of size $r_0$ with
\[
\rho d\le r_0<\rho d+s\le2\alpha d,
\]
such that every chunk $P$ has the following two properties.
\begin{enumerate}[label=(\roman*)]
\item $\bigl\lvert\,\abs{B\cap P}-\abs{B}s/d\,\bigr\rvert\le\alpha s$ for every input block $B$.
\item For every pattern, at least $\delta s/2$ of the groups of $P$ belong to singleton blocks of the partition that the pattern induces on $P$.
In fact these groups are the intersections of $P$ with eligible input blocks that meet $P$ in one group.
\end{enumerate}
\end{lemma}

The chunks are chosen one after another among the groups not yet used, as in \cref{src:10.1:lem1}.
A chunk chosen uniformly at random has property (i), up to an error $\beta s$ and relative to the current fractions of the blocks, except with small probability.
For property (ii) we add one bad event for each pattern, which says that too many chosen groups share an eligible block with another chosen group, and the hypothesis $bs\le cd$ makes this event unlikely.
The expected number of bad events is less than one, and it can be computed exactly for a chunk that is only partly chosen.
The method of conditional expectations then produces a chunk with no bad event.

\begin{proof}
Consider one stage.
Let $U'$ be the set of groups not yet used and put $r=\abs{U'}$.
A new chunk is chosen as long as $r-s\ge\rho d$.
Let $P$ be uniformly distributed among the subsets of $U'$ of size $s$.

\smallskip\noindent
Step 1: deviation events.
For a set $B$ of groups write $\theta_B=\abs{B\cap U'}/r$ for its current fraction and $X_B=\abs{B\cap P}$, and say that $B$ fails if $\abs{X_B-s\theta_B}>\beta s$.
We apply the hypergeometric deviation estimate of \cref{src:10.1:lem1} to every pattern, and also to the auxiliary bipartition of the $d$ groups formed by the union of the eligible blocks of the pattern and its complement.
This controls the deviations of the block counts from their current fractions by $\beta s$.
The estimate in the proof of \cref{src:10.1:lem1} is weighted by size: the failure probabilities of the small blocks of one partition are summed with the help of the block fractions, which add up to one.
For one partition it bounds the sum of the failure probabilities of all blocks by $(32/\beta)e^{-2\beta^2s}+(16/\beta)4^{-\beta s}$.
There are $2K$ partitions here, so the sum of all these failure probabilities is at most
\[
2K\Bigl[(32/\beta)e^{-2\beta^2s}+(16/\beta)4^{-\beta s}\Bigr],
\]
independently of $d$.

\smallskip\noindent
Step 2: collision events.
For a pattern, the collision mass of $P$ is the number of groups of $P$ that lie in eligible blocks containing at least two groups of $P$.
We add one event for each pattern: its collision mass exceeds $\delta s/4$.
Suppose that this event occurs.
A block that contains $k\ge2$ groups of $P$ contains $\floor{k/2}\ge k/3$ disjoint pairs of them.
So there are more than $\delta s/12$ disjoint pairs of sampled groups whose two members lie in the same eligible block, and hence at least
\[
t=\ceil{\delta s/12}
\]
such pairs.

To bound the probability of this event, regard the sample as a uniformly random injection of $s$ positions into $U'$.
Fix a matching of $t$ prescribed pairs of positions and expose the values at these pairs one pair after the other.
Conditionally on the first value of a pair and on the values at all earlier pairs, the second value is uniform among the remaining elements of $U'$.
There are at least $r-s$ of them, since at most $2t-1\le s$ values have been exposed, and fewer than $b$ of them lie in the eligible block of the first value.
So the conditional probability that the second value belongs to that same eligible block is at most $b/(r-s)$.
The argument concerns one pattern at a time and uses no independence between different patterns.
The number of matchings of $t$ pairs is at most $s^{2t}/(2^tt!)\le(6es/\delta)^t$, by $t!\ge(t/e)^t$ and $t\ge\delta s/12$.
A union bound over the matchings shows that the new event has probability at most
\[
\Bigl(\frac{6esb}{\delta(r-s)}\Bigr)^{t}\le4^{-t}.
\]
The inequality follows from \eqref{eq:S15b:mass-s} and the choice of $c$: we have $r-s\ge\rho d$ and $bs\le cd\le\delta\rho d/100$, so the quantity in brackets is at most $6e/100<1/4$.

We enlarge $C$ so that, for $s\ge C\log_2(K+2)$, the sum of these $K$ collision probabilities and of the preceding deviation bound is less than one:
\begin{equation}\label{eq:S15b:potential}
2K\Bigl[(32/\beta)e^{-2\beta^2s}+(16/\beta)4^{-\beta s}\Bigr]+K\,4^{-\ceil{\delta s/12}}<1 .
\end{equation}
This holds at every stage, because the bounds depend neither on $r$ nor on the earlier choices.

\smallskip\noindent
Step 3: derandomization.
The chunk is found by the method of conditional expectations, with exact arithmetic and without sampling.
Suppose that a set $I$ of groups has already been included in the chunk, that $U''$ is the set of undecided groups, and that $s'$ selections remain.
The rest of the chunk is then uniformly distributed among the subsets of $U''$ of size $s'$.
The conditional probability of an ordinary deviation event is a hypergeometric tail, as in the proof of \cref{src:10.1:lem1}.
For the collision event of one pattern we iterate over the input blocks of that pattern, which are disjoint.
For a block $B$ let $f=\abs{B\cap I}$ and $u=\abs{B\cap U''}$.
Selecting $j$ further groups in this block can be done in $\binom{u}{j}$ ways.
It contributes $f+j$ to the collision mass when $B$ is eligible and $f+j\ge2$, and it contributes zero otherwise.
A dynamic program with two indices, the total number of additional groups selected and the total collision mass, sums the products of these binomial counts over the blocks.
Its entries and the denominator $\binom{\abs{U''}}{s'}$ have polynomial bit lengths, and its indices are at most $d$, so it has polynomial size.
Summing the entries with final selected count $s'$ and collision mass above the threshold $\delta s/4$, and dividing by the denominator, gives the conditional probability of the collision event.

The potential is the sum of all these conditional probabilities, over the deviation events and the collision events.
At each undecided group we choose, among the feasible options of inclusion and exclusion, one whose potential is no larger than the current one.
Such an option exists, because the current potential is the average of the two, weighted by the conditional probabilities of inclusion and exclusion.
At the start the potential is less than one by \eqref{eq:S15b:potential}.
At the end it is an integer, the number of events that occur for the chosen chunk, and it is still less than one.
So no failure occurs.
This procedure is polynomial in $K$ and $d$.

\smallskip\noindent
Step 4: drift.
The drift calculation of \cref{src:10.1:lem1} is unchanged.
Removing a chunk with local fractional error at most $\beta$ changes the fraction of any set $B$ among the unused groups by at most $\beta s/(r-s)$.
Since $r-s\ge\rho d$ at every stage, summing over the past stages gives a drift of at most $\beta/\rho$ from the original fraction $\abs{B}/d$.
So the fraction of each chunk that lies in $B$ differs from $\abs{B}/d$ by at most $\beta+\beta/\rho\le\alpha$.
This is property (i).
The stages stop when $r-s<\rho d$, and then the set of unused groups is the leftover set $R$, with $\rho d\le r_0<\rho d+s$; here $\rho d+s\le2\alpha d$ because $s\le\alpha d$.

The same estimate holds for the union of the eligible blocks of every pattern, because its auxiliary bipartition was included.
This union has at least $\delta d$ groups.
Hence every chunk has at least $(\delta-\alpha)s$ groups in eligible blocks, and at most $\delta s/4$ of them collide.
This leaves at least $\delta s/2$ groups of the chunk that are the only group of the chunk in their eligible block, which proves property (ii).
\end{proof}

We now fix the way in which labels are split into digits.
If $m\ge2^{8/\zeta}$, we pad the alphabet to $M=2^L<2m$, where $L=\ceil{\log_2m}$, and represent each group by $L$ binary digits; every factor entry that involves a label outside the original alphabet is set to zero.
For the bounded smaller values of $m$ we use the alphabet itself as a base with one digit, so that $L=1$ and $M=m$.
We write $v$ for the digit alphabet, which is $2$ in the first case and the bounded alphabet $m$ in the second.
The digits are processed in batches.
A full batch consists of
\[
a=\max\Bigl(1,\Bigl\lceil\frac{\log_v(2N)}{\zeta s}\Bigr\rceil\Bigr)
\]
digits of every group, processed simultaneously.
A final partial batch of $q<a$ digits is allowed, and there is only one partial batch.

On one chunk and one batch, the singleton blocks of \cref{src:10.6:lem1} give a rank bound across a cut of the chunk, and the folded rank condenser turns it into a hitting family.

\begin{lemma}\label{src:10.6:lem2}
Let $P$ be a chunk as in \cref{src:10.6:lem1} and let $q\ge1$.
Consider $q$ digits of each group of $P$, that is, $qs$ digit coordinates of alphabet $v$, and let $E$ be an extension of $\F_p$ that contains an element of multiplicative order greater than $2v^{qs}$.
There is an explicit family of at most
\begin{equation}\label{eq:S15b:mass-probes}
(2N)\,v^{q((1-\delta/4)s+1/2)}\le(2N)\,v^{(1-2\zeta)qs}
\end{equation}
rank-one probes over $E$ on these digit coordinates with the following property.
The family hits every nonzero tensor over $E$ on these coordinates that is a sum of at most $N$ partition products, each along the partition that one of the patterns induces on $P$.
The family does not depend on the entries of the tensor.
\end{lemma}

\begin{proof}
Choose a cut of the $s$ groups of $P$ into two sides $P_1$ and $P_2$ that is as balanced as possible, so that the sides have $\floor{s/2}$ and $\ceil{s/2}$ groups, and place all $q$ digits of each group on the side of the group.

Consider one of the products, along the partition induced on $P$ by a pattern $\pi$.
Its blocks are the nonempty sets $B\cap P$ with $B\in\pi$.
Across the cut, the factor on $B\cap P$ has rank at most the smaller of its two side dimensions, $v^{q\min(\abs{B\cap P_1},\abs{B\cap P_2})}$, and the rank of the product is at most the product of these numbers, as in the proof of \cref{src:10.5:lem1}.
A singleton block contributes $q/2$ to the sum of block imbalances of the cut, in the sense of \cref{sec:src:10.4.2}: one of its two sides is empty.
By \cref{src:10.6:lem1} there are at least $\delta s/2$ singleton blocks.
The other blocks contain at most $s-\delta s/2$ groups in total, and the sum of their smaller sides is at most half of this number.
So the rank of each product across the cut is at most $v^{q(s/2-\delta s/4)}$.
The sum has rank at most $N$ times this, and its rank is also capped by the dimension of the shorter side.

We now use the folded rank condenser with two sides, in the version for digits of alphabet $v$ that was already used in \cref{sec:src:10.4.2}.
For $v=2$ it is \cref{src:10.3:thm1} with $s=1$.
For general $v$ the labels are expanded in base $v$ in place of binary expansions, and the construction and its proof are the same.
A tuple of labels on the digits of $P_1$ is encoded as the exponent of a variable $z_0$, and a tuple on the digits of $P_2$ as the exponent of $z_1$, by writing the labels in base $v$ at fixed positions as in Step 2 of the proof of \cref{src:10.5:thm1}.
A tensor $T$ on the $qs$ digit coordinates becomes a polynomial $T(z_0,z_1)$, of degrees less than $v^{q\floor{s/2}}$ and $v^{q\ceil{s/2}}$.
Let $\omega\in E$ have order greater than $2v^{qs}$.
The probes are the evaluations $T\mapsto T(t_0,\omega^{j}t_0)$, where $j$ runs over the nonnegative integers below the rank bound and $t_0$ runs over a fixed set of distinct elements of $E$ whose number is the maximum degree of a fold plus one.
The proof of the folded condenser is the Vandermonde argument on distinct leading degrees of \cref{src:10.3:lem1}, which is recalled in Step 4 of the proof of \cref{src:10.5:thm1}: if $T\neq0$ has rank at most the rank bound, some fold $T(t,\omega^{j}t)$ with $j$ below the rank bound is a nonzero polynomial, and it is then nonzero at one of the chosen elements $t_0$.
The argument is carried out over an extension of characteristic $p$, and it allows arbitrary entries of $T$ in that extension.
The maximum degree of a fold plus one is at most $v^{q\floor{s/2}}+v^{q\ceil{s/2}}-1\le2v^{q\ceil{s/2}}$.
Multiplying this by the rank bound, the number of probes is at most
\[
2v^{q\ceil{s/2}}\cdot N\,v^{q(s/2-\delta s/4)}\le(2N)\,v^{q((1-\delta/4)s+1/2)} .
\]
The probes are rank one across the digits.
The evaluation at $z_0=t_0$ multiplies the entry at a tuple of labels by the product, over the digits of $P_1$, of $t_0$ raised to the label times the power of $v$ that belongs to the position of the digit.
So the vector on the digit at position $k$ is $(1,\theta,\theta^2,\dots,\theta^{v-1})$ with $\theta=t_0^{v^k}$, and the same holds on $P_2$ with $\omega^{j}t_0$ in place of $t_0$.

The second inequality in \eqref{eq:S15b:mass-probes} says that $(1-\delta/4)s+1/2\le(1-2\zeta)s$.
It holds because $\zeta\le\delta/16$ and $s\ge4/\delta$, and the latter is ensured by \eqref{eq:S15b:mass-s} after increasing $C$ once more to absorb this harmless rounding.
\end{proof}

\begin{proof}[Proof of \cref{src:10.6:thm1}]
The algorithm computes the chunks and the leftover set $R$ of \cref{src:10.6:lem1}, and one field $E$ for all stages, described below.
It builds a tree of residual tensors, as in the proof of \cref{src:10.1:thm1}.
The root is the input, padded if $m\ge2^{8/\zeta}$.
A node is stored as at most $N$ partition products with the original patterns, with factor tables over $E$ on the digit coordinates that are not yet contracted.
The batches of digits are processed in order.
Within a batch of $q$ digits, the chunks are processed one after the other, and then the leftover groups.
To process a chunk $P$, every current node receives one child for each probe of the family of \cref{src:10.6:lem2} for $P$ and $q$, namely its contraction with this probe on the $q$ current digits of the groups of $P$.
To process a leftover group, every current node receives its $v^q$ slices at the values of the $q$ current digits of that group; we call this dense processing.
After the last batch every node is a scalar, and the algorithm reports that $F=0$ if and only if all these scalars are zero.

\smallskip\noindent
Step 1: correctness.
The probes are products of vectors on individual digits, so by \cref{src:10.1:lem3}(i) each original block is contracted independently, and a child is again a sum of at most $N$ partition products with the original patterns.
Every nonzero residual has a nonzero slice on the current digits of the chunk, obtained by fixing the other digits.
This slice is a sum of at most $N$ partition products along the partitions induced on $P$, so some probe of the family hits it.
By \cref{src:10.1:lem3}(ii), branching over all probes and contracting therefore preserves the property of being zero, and the same holds for dense processing.
By induction over the tree, $F=0$ if and only if every leaf is zero.

\smallskip\noindent
Step 2: the number of probes.
For a full batch, $q=a$ and $2N\le v^{\zeta as}$ by the definition of $a$, so the family \eqref{eq:S15b:mass-probes} has at most $v^{(1-\zeta)as}$ probes.
For the last partial batch we use the same bounds, except that the prefactor $2N$ remains, and we charge it once for each chunk.
At most $d/s$ such prefactors are paid along a branch, and this includes the case in which the only batch is partial.

\smallskip\noindent
Step 3: the field.
We use one common field $E$ for all stages.
Its multiplicative group must have a generator of order greater than $2v^{qs}$ for the largest batch that is processed, and $qs\le as\le\log_v(2N)/\zeta+s$.
So $E$ can be chosen of cardinality $\poly(N)\,v^{O(s)}$.
An irreducible polynomial and a primitive element are constructed by exhaustive search in time polynomial in this cardinality, and trial tests for factors suffice.
This is an additive preprocessing cost.
It is $\poly(N)$ times a fixed power of $v^{s}$, and it is absorbed since $s\le cd\le\alpha d$, after decreasing $\alpha$ and $c$ if needed.
Neither the field nor the families of rank-one probes depend on the entries that are contracted, so the probes can be enumerated once and reused in all branches.
For a bounded alphabet $v=m$ there is no padding, and in the padded case $v=2$ and $M<2m$.

\smallskip\noindent
Step 4: the cost.
We write exponents in base $v$.
We ignore the factors $2N$ of the final partial batch in these exponents and charge their product, which is $(2N)^{O(d/s)}$, separately.
A completed batch of $q$ digits multiplies the number of branches by at most $v$ to the power
\[
q\bigl[(1-\zeta)(d-r_0)+r_0\bigr]\le(1-\zeta/2)\,qd ,
\]
because $r_0\le2\alpha d\le d/2$.
Consider the moment after $\ell$ completed digit levels at which the chunks already processed in the current batch of $q$ digits contain $u$ original groups.
The exponent of the number of parent branches is at most
\[
(1-\zeta/2)\,\ell d+(1-\zeta)\,qu .
\]
By property (i) of \cref{src:10.6:lem1}, every original block $B$ has lost at least $q(\abs{B}u/d-\alpha u)$ digits of the current batch, and it has lost $\ell\abs{B}$ digits before.
Therefore the exponent of the size of a factor table at a parent is at most
\[
(L-\ell)h-qhu/d+q\alpha u ,
\]
where we used $\abs{B}\le h$ and $L-\ell-qu/d\ge0$.
Write $t=\ell+qu/d$, so that $0\le t\le L$.
The two exponents add up to at most
\[
(1-\zeta/2)\,td+(1-\eta)(L-t)\,d+\alpha Ld\le\bigl(1-\min(\eta,\zeta/2)\bigr)Ld+\alpha Ld .
\]
This is an interpolation between the exponent of the original tables, at $t=0$, and the exponent of the full number of branches, at $t=L$.
Creating the children of the next chunk adds at most $qs\le\alpha Ld$.
Dense processing of the leftover groups can instead add $qr_0\le2\alpha Ld$, where we ignore the further shrinking of the tables, which only helps.
Since $\zeta/2\le\eta$, the exponent is at most $(1-\zeta/2+3\alpha)Ld$ at every operation.
Each contraction scans the explicit tables of its parent, with an overhead polynomial in $N$, $d$, $\log M$ and the bit size of the extension.
The number of scheduled stages is polynomial in $d$ and $L$.
Since $v^L=M$ and $3\alpha\le\zeta/4$, the full time is
\[
(N+2)^{O(1+d/s)}\,\poly(d,\log M)\,M^{(1-\zeta/4)d},
\]
after decreasing constants if necessary to absorb the preprocessing.
For $m\ge2^{8/\zeta}$ the padding contributes at most $2^d\le m^{\zeta d/8}$, and for smaller $m$ there was no padding.
This gives \eqref{eq:S15b:mass-time}.

\smallskip\noindent
Step 5: the witness.
If a leaf of the tree is nonzero, the probe vectors on the path to it, together with the standard coordinate vectors chosen at the leftover groups, form a rank-one probe on all digit coordinates whose contraction with the input is nonzero.
By \cref{src:10.1:lem4} we successively replace each probe vector on each digit by a standard coordinate vector, keeping the value nonzero; this uses linearity, and each trial is a contraction of the original factor tables.
The extra cost is $\poly(N,d,\log M)\,M^h$, since the digit alphabet is bounded.
The coefficient found in the padded tensor must be a coefficient of the original input, which is the requested witness.

\smallskip\noindent
Step 6: the stronger branch.
If $s\ge C'\log_2(N+2)$ for a sufficiently large fixed $C'$, then $\log_v(2N)\le\zeta s$ and $a=1$.
No prefactor of a partial batch is paid, and the work has a fixed polynomial dependence on $N$.

\smallskip\noindent
Step 7: the two consequences.
Let $s=\floor{cd/b}$, so that $bs\le cd$.
If $b\log_2(K+2)\le c'd$ with $c'\le c/(C+1)$, then $cd/b\ge(C+1)\log_2(K+2)\ge C\log_2(K+2)+1$, hence $s\ge C\log_2(K+2)$ and \eqref{eq:S15b:mass-s} holds.
Moreover $s\ge cd/(2b)$, so $d/s\le2b/c$ and the term exponent in \eqref{eq:S15b:mass-time} is $O(1+b)$, which is $o(d)$ when $b=o(d)$.
This is (i).
For (ii) we may assume $C'\ge C$.
If $b\log_2(N+2)\le c'd$ with $c'\le c/(C'+1)$, the same computation gives $s\ge C'\log_2(N+2)\ge C\log_2(K+2)$, and Step 6 applies.
\end{proof}

The next example shows that the hypothesis of \cref{src:10.6:thm1} reaches families of partitions that the common fractional margins of \cref{src:10.4:thm1} do not.

\begin{example}\label{src:10.6:ex1}
Take $d=2^k$, index the groups by $\F_2^k$, and let $r=\ceil{2\log_2k}$, for large $k$.
For every subspace $W$ of dimension $r$ of the dual vector space, include the partition of $\F_2^k$ into the cosets of $W^{\perp}$.
Every block has size $b=2^{k-r}=\Theta(d/k^2)$, and there are $K\le d^{\,r}$ patterns.
Hence $b\log(K+2)/d=O(r/k)=o(1)$.
For one product per pattern, or more generally for $\log N=O(kr)$, the branch of \cref{src:10.6:thm1} with a fixed polynomial dependence on $N$ applies.
The blocks are neither of bounded size nor of size of order $\sqrt d$.

This family has no common fixed positive fractional margin: for every fractional cut of sum zero, some partition of the family has margin $o(d)$ in the sense of \cref{src:10.4:def1}.
Let $w$ be balanced weights, that is, $w_x\in[-1/2,1/2]$ for $x\in\F_2^k$ and $\sum_xw_x=0$, and write $\hat w(\chi)=\sum_xw_x\chi(x)$ for a character $\chi$.
The block masses of the partition given by $W$ are the sums of $w$ over the cosets of $W^{\perp}$, and the sum of their squares is
\[
2^{-r}\sum_{\chi\in W}\abs{\hat w(\chi)}^2 .
\]
Indeed the indicator function of $W^{\perp}$ is $2^{-r}\sum_{\chi\in W}\chi$, so the mass of the coset of $x_0$ is $2^{-r}\sum_{\chi\in W}\chi(x_0)\hat w(\chi)$, and the characters in $W$ are orthogonal on the $2^r$ cosets.
For a uniformly random $W$, each nonzero character is present in $W$ with probability $(2^r-1)/(d-1)$, and the coefficient of the trivial character is zero because $w$ is balanced.
Parseval's identity gives $\sum_{\chi}\abs{\hat w(\chi)}^2=d\sum_xw_x^2\le d^2/4$, so the expected sum of squares is at most $d^2/(4(d-1))$.
Some $W$ has a sum of squares that is no larger.
By the Cauchy--Schwarz inequality over its $2^r$ blocks, the margin of this partition under $w$, which is the sum of the absolute values of its block masses, is $O(\sqrt{2^rd})=o(d)$.

Thus this explicit list of scopes separates the present algorithm, which has a fixed saving, from common fractional rank bounds that depend on the geometry alone.
Its long chains of large intersections likewise need not meet the height criterion of the fragmentation theorem for shared DAGs, \cref{app:PG:height}.
The example does not cover the original Walsh bipartitions of \cref{src:10.4:prop2}, which are the case $r=1$ of this construction and have zero eligible mass for $b=o(d)$.
\end{example}

For a fixed threshold the two logarithmic conditions of \cref{src:10.6:thm1} can be dropped.
The reason is that a bounded threshold gives all the admissible patterns a common fractional margin in the sense of \cref{src:10.4:def1}, under one explicit weighting of the groups.
The weighting gives a small set of groups the weight $1/2$ and spreads the opposite weight evenly over the other groups.
A block of bounded size then cannot have total weight close to zero.
The vector is known, so the third part of \cref{src:10.4:thm1} applies, and it gives a polynomial dependence on the number of terms.
This test is the last step of the fragmentation algorithms of \cref{sec:src:10.7} when the threshold is fixed.

\begin{proposition}\label{loc:S15b:fixed-threshold}
Fix a prime $p$, constants $0<\eta,\delta<1$ and an integer $b\ge1$.
Let $F$ be a sum of $N\ge1$ explicit partition products over $\F_p$ on $d$ groups of alphabet at most $m\ge2$, with all scopes of size at most $h\le(1-\eta)d$.
Assume that in every pattern the blocks of size at most $b$ cover at least $\delta d$ groups.
Then there is a deterministic zero test with witness, returning a coefficient of the original input, in time
\[
(N+2)^{O_{p,\eta,\delta,b}(1)}\,\poly_{p,\eta,\delta,b}(d,\log(2m))\,m^{(1-\epsilon)d},
\]
where $\epsilon>0$ depends only on $p$, $\eta$, $\delta$ and $b$.
No condition on $N$ or on the number of patterns is imposed.
\end{proposition}

\begin{proof}
If $d<2(2b+1)$, the number of groups is bounded in terms of $b$.
The test of \cref{src:8.1} for a fixed number of groups then costs $m^h(N+d+2)^{\exp(O(d))}$ operations, which is of the stated form because $h\le(1-\eta)d$.

Let $d\ge2(2b+1)$.
Put $\sigma=\floor{d/(2b+1)}$, let $S$ be the set of the first $\sigma$ groups, and put
\[
\kappa=\frac{\sigma}{2(d-\sigma)},\qquad w_i=\tfrac12\ \ (i\in S),\qquad w_i=-\kappa\ \ (i\notin S).
\]
Then $\sum_iw_i=\sigma/2-\kappa(d-\sigma)=0$.
From $\sigma\le d/(2b+1)$ we get $d-\sigma\ge2b\sigma$, hence $\kappa\le1/(4b)$, and in particular $w\in[-1/2,1/2]^d$.
From $d\ge2(2b+1)$ we get $\sigma>d/(2b+1)-1\ge d/(2(2b+1))$, hence
\[
\kappa\ge\frac{\sigma}{2d}\ge\frac{1}{4(2b+1)} .
\]

Let $B$ be a set of groups with $1\le\abs{B}\le b$, and let $j=\abs{B\cap S}$.
Then $\sum_{i\in B}w_i=j/2-(\abs{B}-j)\kappa$.
If $j=0$, this number has absolute value $\kappa\abs{B}$.
If $j\ge1$, it is at least $1/2-(b-1)\kappa\ge1/2-(b-1)/(4b)>1/4\ge\kappa b\ge\kappa\abs{B}$.
In both cases
\[
\Bigl\lvert\sum_{i\in B}w_i\Bigr\rvert\ge\kappa\abs{B} .
\]
Let $\pi$ be a pattern of the input.
Its blocks of size at most $b$ cover at least $\delta d$ groups, so
\[
D_\pi(w)\ge\sum_{B\in\pi:\ \abs{B}\le b}\kappa\abs{B}\ge\kappa\,\delta d\ge\frac{\delta}{4(2b+1)}\,d .
\]
Fix a rational number $\gamma$ with $0<\gamma\le\delta/(4(2b+1))$; it satisfies $\gamma<1/2$.
The vector $w$ is a fractional cut of sum zero under which every pattern of the input has margin at least $\gamma d$.
It is explicit, its entries are rational with denominator $2(d-\sigma)$, and it depends only on $d$ and $b$.
We supply it to the algorithm of \cref{src:10.4:thm1}(iii), which rounds it to a constant denominator.
That algorithm is a deterministic zero test with witness, and by part (iii) of \cref{src:10.4:thm1} its running time is $(N+2)^{O_{p,\eta,\gamma}(1)}\,\poly_{p,\eta,\gamma}(d,\log(2m))\,m^{(1-\epsilon)d}$ for a fixed $\epsilon>0$.
This is the claim.
\end{proof}

For a threshold that grows with $d$ a common margin need not exist, as \cref{src:10.6:ex1} shows.
Accordingly the margin $\delta/(4(2b+1))$ of the proof tends to zero as $b$ grows.

\subsection{Weighted fragmentation of crossing scopes}
\label{sec:src:10.7}

The hypothesis of \cref{sec:src:10.6} fails when the supplied partitions consist of large blocks.
Large blocks of different partitions may cross: we say that two scopes cross when they meet and neither contains the other.
Crossing can be used.
A projection step of the same kind as the projection in the proof of \cref{src:9.1} replaces every factor on a large scope $B$ by a combination of products of tables on the pieces $B\cap C$, where $C$ runs over the blocks of another partition.
We call this the fragmentation of $B$.
The pieces that are small add to the small-scope mass, and when enough mass has been created a test for small-scope mass finishes.
If all intersections of distinct scopes are bounded, all pieces are small; this is the hypothesis of \cref{app:PG:span}, in the last row of \cref{tab:S15a:regimes}.
In this subsection only a part of each large scope has to break into small pieces.
A large scope receives a weight, which is a lower bound for the number of its groups that end up in small pieces.
The hypothesis is that in every partition these weights, together with the sizes of the blocks that are small from the start, add up to at least $\delta d$.
There are two results.
In the first, each large scope is fragmented once, and both size thresholds may grow.
In the second, fragmentation is repeated in several stages on a shared coefficient DAG, for a fixed small threshold, and the scopes to be fragmented are selected in advance.
Both are uniform algorithms.
Both are recursive: to fragment a scope, the algorithm calls itself on the smaller set of groups from which this scope has been removed.
We describe the two recursions in full and prove that they are correct and that they have the stated cost.

\subsubsection{A yield condition with growing thresholds}
\label{sec:src:10.7.1}

Fix a prime $p$ and constants $0<\eta,\delta<1$.
The input consists of $N$ explicit partition products on $d$ groups of alphabet at most $m\ge2$, over $\F_p$.
We write $F$ for their sum and $\mathcal P$ for the list of their distinct partitions, with $\abs{\mathcal P}=K\le N$.
A block of a partition in $\mathcal P$ is called an original scope, and every original scope has size at most $h\le(1-\eta)d$.
Let integers $1\le b<\ell\le h$ be given; both may grow.
The number $b$ is the threshold for small scopes, and the scopes of size at least $\ell$ are the ones that will be fragmented.

Let $B$ be an original scope of size at least $\ell$, and let $\pi\in\mathcal P$ be a partition that does not have $B$ as a block.
The blocks $C$ of $\pi$ cut $B$ into the pieces $B\cap C$.
When $B$ is fragmented along $\pi$, the pieces of size at most $b$ become small scopes and the other pieces stay large.
The yield of $B$ is the number of groups of $B$ that lie in small pieces, for the least favourable $\pi$.

\begin{definition}\label{src:10.7:def1}
For an original scope $B$ of size at least $\ell$, the guaranteed fragmentation yield of $B$ is
\begin{equation}\label{eq:S15b:yield}
y(B)=\min_{\substack{\pi\in\mathcal P\\ B\notin\pi}}\ \sum_{C\in\pi:\ 0<\abs{B\cap C}\le b}\abs{B\cap C}.
\end{equation}
If no partition occurs in the minimum, we set $y(B)=\abs{B}$.
The designated family $\mathcal L$ consists of all original scopes of size at least $\ell$ with positive yield.
The score of a partition $\pi\in\mathcal P$ is
\begin{equation}\label{eq:S15b:score}
Y(\pi)=\sum_{C\in\pi:\ \abs{C}\le b}\abs{C}\ +\sum_{B\in\pi\cap\mathcal L}y(B).
\end{equation}
\end{definition}

The convention $y(B)=\abs{B}$ is safe.
If no partition avoids $B$, all summands contain $B$, and the projection step for $B$, which then has no remaining products to compare with, either exposes a nonzero coefficient or projects the entire sum to zero.
This is explained in the proof of \cref{src:10.7:lem1}.

The only promise on the geometry is that $Y(\pi)\ge\delta d$ for every supplied partition $\pi$.
In particular there is no upper bound on a large intersection $B\cap C$ of a designated scope with a distinct scope.
The values \eqref{eq:S15b:yield}, and with them the designated family and the scores, are computed directly from the list of partitions in time polynomial in $K$ and $d$.
No geometric search is hidden in the hypothesis.

The theorem gives a term exponent of order $(1+b)(1+d/\ell)$, which is sublinear in $d$ when $b$ is small compared with $\ell$.

\begin{theorem}\label{src:10.7:thm1}
Assume that $Y(\pi)\ge\delta d$ for every $\pi\in\mathcal P$.
There are constants $c,\epsilon>0$ depending only on $p$, $\eta$, $\delta$ such that if $b\log_2(K+2)\le c\ell$, a deterministic zero test with witness, returning a coefficient of the original input, runs in time
\begin{equation}\label{eq:S15b:yield-time}
(N+d+2)^{O_{p,\eta,\delta}((1+b)(1+d/\ell))}\,\poly(\log(2m))\,m^{(1-\epsilon)d}.
\end{equation}
Moreover the following hold.
\begin{enumerate}[label=(\roman*)]
\item If $b/\ell\to0$, the exponent of $N$ is $o(d)$ uniformly in $m$, with an overhead polynomial in the degree, by the usual fallback for a small number of terms.
\item In the stronger regime $b\log_2(N+2)\le c\ell$, the exponent $(1+b)(1+d/\ell)$ can be replaced by $1+d/\ell$; thus $\ell\to\infty$ suffices for sublinearity there.
\item For fixed $b$, the same conclusion with exponent $O(1+d/\ell)$ holds without either logarithmic condition, by the test for small-scope mass at a constant threshold, \cref{loc:S15b:fixed-threshold}.
\end{enumerate}
\end{theorem}

The proof runs a recursion, which we call the span recursion, and estimates the pieces that it produces.
The recursion fragments the designated scopes of the input and then hands a list of products with enough small-scope mass to \cref{src:10.6:thm1}.
To fragment a scope $B$ it needs a basis of the arrays that multiply the factors on $B$, and it finds this basis by zero tests on the smaller domain from which $B$ has been removed.
These are the recursive calls.
The next paragraphs describe one invocation and show that it does not change the tensor.
The yields and the scores enter in \cref{src:10.7:lem1,src:10.7:lem2}, the size of the resulting list is bounded in \cref{src:10.7:lem3}, and the cost is counted in the proof of the theorem.

An invocation of the recursion receives a sum of at most $N$ partition products on a set of groups, its surviving domain.
Throughout \cref{sec:src:10.7} the letter $D$ denotes the number of groups of the surviving domain.
The first invocation receives $F$ on all $d$ groups.
Put $\tau=\min(\eta,\delta)/4$.
If $D\le(1-\tau)d$, the invocation evaluates all coefficients on its domain; we call this the dense cutoff.
Above the cutoff it processes, one after the other, the designated scopes that are blocks of its products.
Let $B$ be one of them.
We group all occurrences of factors on $B$ into
\[
X_B=\sum_{j=1}^{r}f_j\otimes G_j ,
\]
where $f_j$ is a factor table on $B$ and $G_j$ is the product of the other factors of the same term, and we let $H_B$ be the sum of the remaining products.
The tensor of the invocation is $X_B+H_B$.

For a coordinate $w$ of the complementary domain, consider the evaluation vector $(G_j(w))_j\in\F_p^{\,r}$.
The invocation finds a basis of the span of these vectors, in the form of pivot coordinates $w_1,w_2,\dots$ at which the evaluation vectors are independent.
This takes at most $r\le N$ queries, each of which is a zero test with witness on the smaller domain, applied to a linear combination of the $G_j$.
The basis is built incrementally, as in the proof of \cref{src:9.1}: a witness of a nonzero combination is a new pivot, and a zero combination certifies a linear dependence.
In detail, suppose that pivots $w_1,\dots,w_t$ with independent evaluation vectors have been found, together with a space $Z$ of coefficient vectors $c\in\F_p^{\,r}$ for which $\sum_jc_jG_j=0$ has been certified.
The coefficient vectors $c$ with $\sum_jc_jG_j(w_k)=0$ for all $k\le t$ form a space of dimension $r-t$ that contains $Z$.
If it is larger than $Z$, the invocation takes a vector $c$ of this space outside $Z$ and queries the combination $\sum_jc_jG_j$, which is a sum of at most $N$ partition products on the complementary domain.
If the query returns a witness $w$, then $\sum_jc_jG_j(w)\neq0$, so the evaluation vector at $w$ is not in the span of the evaluation vectors at $w_1,\dots,w_t$, and $w$ becomes the pivot $w_{t+1}$.
If the query reports zero, $c$ is added to $Z$.
Each query increases $t+\dim Z$ by one, and $t+\dim Z\le r$, so at most $r$ queries are made.
At the end $Z$ consists of all coefficient vectors that vanish on the evaluation vectors at the pivots, and each of them vanishes on every evaluation vector.
Hence every evaluation vector is a linear combination of the evaluation vectors at the pivots.
Each query is a recursive invocation.
Its domain has lost the entire designated scope $B$, and it retains only the terms that contain this whole block.
The other blocks of a retained product are unchanged; they are neither shortened nor split.

We regard $X_B$ as a matrix whose rows are indexed by the coordinates of $B$ and whose columns are indexed by the coordinates $w$ of the complementary domain.
Its column at $w$ is the table $X_B|_w=\sum_jG_j(w)f_j$ on $B$.
By the last property of the pivots, every column of $X_B$ is a linear combination of the columns at the pivots.
Take independent columns $v_k=X_B|_{w_k}$ of $X_B$ at pivots of the span just found, so that the $v_k$ are a basis of the column space of $X_B$.
These are explicit tables on $B$.
If the tensor of the invocation is zero, then $v_k=-H_B|_{w_k}$ for every $k$, and the invocation checks these equalities of full tables.
A failed check, at a coordinate $x$ of $B$, gives a nonzero coefficient of the tensor of the invocation at $(x,w_k)$.
If all checks succeed, every occurrence $f_j$ is projected onto the column space of $X_B$, by interpolation at coordinates of $B$ at which the columns $v_k$ are independent.
That is, the invocation finds by elimination as many coordinates $x_l$ of $B$ as there are columns $v_k$, such that the square matrix $(v_k[x_l])$ is invertible, and it replaces a table $f$ on $B$ by the combination $\sum_ka_kv_k$ whose values at the coordinates $x_l$ are those of $f$.
This projection is linear and fixes every $v_k$.
So it fixes the column space, it preserves $X_B=\sum_jf_j\otimes G_j$ when it is applied to every $f_j$, and hence it preserves the whole tensor of the invocation.
Each projected factor is a linear combination of at most $N$ of the checked columns.
Each checked column is minus a sum of at most $N$ products: for each product of $H_B$, the product of the restrictions of its factors to $B$.

The modified explicit tables are kept at their old scopes until every designated scope of the invocation has been processed, and their factored replacement expressions are stored separately.
Later projections change only factors on other original scopes.
They change neither the shape of the stored expressions nor the values of the tables that were projected before.
Thus all intermediate tensors are equal to the tensor of the invocation, and all stored representations are exact.
At the end of the invocation the stored expressions are expanded simultaneously.
The result is an explicit list of partition products for the same tensor, which we call the expanded list.

\begin{lemma}\label{src:10.7:lem1}
Consider an invocation above the cutoff and a designated scope $B$ that it processes.
In every product of every checked column $-H_B|_{w_k}$, the factors on pieces of size at most $b$ cover at least $y(B)$ groups of $B$.
If no pattern of the invocation avoids $B$, the step for $B$ either returns a witness or replaces all factors on $B$ by zero.
\end{lemma}

\begin{proof}
Some of the resulting factors on pieces $B\cap C$ may be large, and the claim concerns only the small ones.
Consider the first invocation.
A product of $H_B$ has a partition $\pi\in\mathcal P$ with $B\notin\pi$.
Its restriction at $w_k$ is a product of tables on the nonempty pieces $B\cap C$, $C\in\pi$, times scalars from the blocks that do not meet $B$.
The pieces of size at most $b$ cover $\sum_{C\in\pi:\,0<\abs{B\cap C}\le b}\abs{B\cap C}\ge y(B)$ groups, by \eqref{eq:S15b:yield}.

The same bound holds in every recursive invocation.
Its surviving domain is obtained by deleting whole blocks, and the patterns that it retains are restrictions of original patterns to the blocks that survive.
A designated scope $B$ that it processes is wholly contained in the current domain.
If a restricted pattern does not contain $B$, its original pattern did not contain $B$ either, because an original block cannot have been removed when all of its groups remain.
The deleted blocks are disjoint from the current domain, hence from $B$.
Consequently the intersections with $B$ in \eqref{eq:S15b:yield} are unchanged.
The patterns of the invocation that avoid $B$ are restrictions of some of the original patterns that avoid $B$, and a minimum over fewer patterns can only be larger.
So the bound $y(B)$ remains valid.

Suppose that no pattern of the invocation avoids $B$.
Then $H_B=0$, and the checks compare the columns $v_k$ with zero.
A nonzero column fails the check and gives a witness.
If all columns $v_k$ vanish, the column space of $X_B$ is zero and the projection replaces every factor on $B$ by zero.
Zero replacement factors contribute no expanded product, and no estimate of mass is needed for them.
This also justifies the convention $y(B)=\abs{B}$.
\end{proof}

\begin{lemma}\label{src:10.7:lem2}
Consider an invocation above the cutoff, on a surviving domain of $D$ groups.
In every product of its expanded list, the blocks of size at most $b$ cover at least $(\delta/2)D$ groups.
Moreover every scope of the expanded list has size at most $h$, and $h/D\le1-\eta/2$.
\end{lemma}

\begin{proof}
A product of the invocation has a pattern $\pi'$ that is the restriction of an original pattern $\pi$ to the surviving blocks.
An expanded product that comes from it inherits the blocks of $\pi'$ of size at most $b$.
These small blocks are not designated, since designated scopes have size at least $\ell>b$, so their factors are not replaced.
For every designated block $B\in\pi'\cap\mathcal L$, which has been processed, the expanded product contains one product of the stored replacement of the factor on $B$.
By \cref{src:10.7:lem1} the small factors of that product cover at least $y(B)$ groups of $B$.
These contributions are disjoint, because the blocks of $\pi'$ are disjoint.
So the blocks of size at most $b$ of the expanded product cover at least the part of the score \eqref{eq:S15b:score} of $\pi$ that belongs to the surviving blocks.

The invocation has removed at most $d-D$ groups from the score of each of its surviving original patterns.
Indeed deletion is always of entire blocks, and the contribution of a removed block to the score is at most the cardinality of that block: it is $\abs{C}$ for a small block, it is $y(B)\le\abs{B}$ for a designated one, and it is zero otherwise.
The retained score is therefore at least $\delta d-(d-D)$.
Above the cutoff $d-D<\tau d\le\delta d/4$, so
\[
\delta d-(d-D)\ge\tfrac34\,\delta d\ge(\delta/2)\,D .
\]
Thus every expanded product has small-scope mass at least $(\delta/2)D$ at threshold $b$, even though its remaining large blocks can overlap arbitrarily between different terms.

The scopes of the expanded list are original scopes or pieces of original scopes, so their size is at most $h$.
Above the cutoff $D>(1-\tau)d\ge(1-\eta/4)d$, and $h\le(1-\eta)d$, so $h/D\le(1-\eta)/(1-\eta/4)\le1-\eta/2$.
So the expanded list is admissible relative to its own domain.
\end{proof}

\begin{lemma}\label{src:10.7:lem3}
The expanded list of an invocation has at most $M$ products and at most $K'$ distinct patterns, where
\[
M\le(N+2)^{1+2d/\ell},\qquad K'\le(K+2)^{1+d/\ell}.
\]
If $b\log_2(K+2)\le c\ell$, then
\[
b\log_2(K'+2)\le O\bigl(b(1+d/\ell)\log_2(K+2)\bigr)\le O(cd).
\]
\end{lemma}

\begin{proof}
At an invocation there are still at most $N$ products before the expansion.
Each original partition contains at most $d/\ell$ designated scopes, because they are disjoint and have size at least $\ell$.
The replacement of a projected factor is a combination of at most $N$ checked columns, each a sum of at most $N$ products, so it has at most $N^2$ products.
Hence the expanded list has at most $N\cdot(N^2)^{d/\ell}\le(N+2)^{1+2d/\ell}$ products.

The partition pattern of each replacement is the restriction to $B$ of one original pattern, and it does not depend on the factors or on the choice of the pivots.
An expanded pattern is therefore determined by the pattern of the product and by one original pattern for each of its at most $d/\ell$ designated blocks.
So the number of distinct expanded patterns is at most $K\cdot K^{d/\ell}\le(K+2)^{1+d/\ell}$, whether or not the new scopes are small.
Finally $K'+2\le(K+2)^{2+d/\ell}$, and with $b\log_2(K+2)\le c\ell$ and $\ell\le d$,
\[
b\log_2(K'+2)\le(2+d/\ell)\,b\log_2(K+2)\le(2+d/\ell)\,c\ell\le3cd .
\]
\end{proof}

\begin{proof}[Proof of \cref{src:10.7:thm1}]
Consider an invocation above the cutoff, with a surviving domain of $D>(1-\tau)d$ groups.
By \cref{src:10.7:lem2} its expanded list satisfies the hypotheses of \cref{src:10.6:thm1} on its own domain, with the reduced margins $\eta/2$ and $\delta/2$ in place of $\eta$ and $\delta$.
It has at most $M$ products and $K'$ patterns, with the bounds of \cref{src:10.7:lem3}.
We decrease $c$ so that the estimate of \cref{src:10.7:lem3} meets the condition of \cref{src:10.6:thm1} on $b\log_2(K'+2)$ for the surviving domain and the reduced margins, and we apply that theorem with its chunk length $s=\floor{c_0D/b}$, where $c_0$ is its fixed small constant.
Its term exponent is $O(1+b)$, as an exponent of $M+2$.
It is a fixed constant if $b\log(N+2)\le c\ell$, by the analogous estimate for $b\log(M+2)$, namely $b\log_2(M+2)\le(2+2d/\ell)\,b\log_2(N+2)\le4cd$.
If $b$ is fixed, we use instead \cref{loc:S15b:fixed-threshold} for small-scope mass at a constant threshold, with the margins $\eta/2$ and $\delta/2$; it requires neither logarithmic hypothesis and has a constant term exponent.
In each case this terminal test decides whether the tensor of the invocation is zero, and it returns a witness if it is not.

It remains to count.
Each recursive branch removes at least $\ell$ groups, so the depth of the recursion is at most $d/\ell$.
An invocation processes at most $Nd/\ell$ designated scopes and makes at most $N$ queries for each of them, so the number of its queries is polynomial in $N$ and $d$.
Its table computations, which are the columns $v_k$, the tables $H_B|_{w_k}$, the checks and the projections, take at most $\poly(N,d)\,m^h$ operations, because all these tables are tables on scopes of size at most $h$.
The dense cutoff costs at most $\poly(N,d)\,m^{(1-\tau)d}$ operations, and it also gives a witness.
So there are at most $(N+d+2)^{O(1+d/\ell)}$ invocations.
The terminal test of one invocation costs $(M+2)^{O(1+b)}\poly(d,\log(2m))\,m^{(1-\epsilon')D}$, where $\epsilon'$ is the saving of \cref{src:10.6:thm1} for the reduced margins, and $(M+2)^{O(1+b)}=(N+2)^{O((1+b)(1+d/\ell))}$.
We multiply these bounds and take $\epsilon$ below the constants of the cutoff and of the terminal test.
This proves \eqref{eq:S15b:yield-time}.

Correctness is proved by induction on the surviving domain.
Every span query is on a smaller domain, and every projection that passes its checks, as well as the final expansion, preserves the tensor of the invocation.
So an invocation that returns no witness from a failed check hands to its terminal test a list of products whose sum is its own tensor, and the answer of the terminal test is the answer for this tensor.
A witness returned by the first invocation is a coordinate of the original input.

For (i), let $\gamma$ be the constant of \cref{src:10.1:cor1}.
For $N\le d^{\gamma}$ we use \cref{src:10.1:cor1} directly.
Otherwise $d<N^{1/\gamma}$, and the factor of the degree is absorbed into a fixed power of $N$, since $N+d+2\le(N+2)^{1+1/\gamma}$.
If $b/\ell=o(1)$, then $\ell\to\infty$ and $(1+b)(1+d/\ell)=1+b+d/\ell+bd/\ell=o(d)$, as claimed.
For (ii) and (iii) the terminal test has a constant term exponent, as an exponent of $M+2$, and $(M+2)^{O(1)}=(N+2)^{O(1+d/\ell)}$.
\end{proof}

\begin{remark}\label{src:10.7:rem1}
The hypothesis $Y(\pi)\ge\delta d$ is strictly weaker than the premise of bounded intersections of \cref{app:PG:growing}.
\Cref{src:10.7:thm1} is not a claim of separation from all other algorithms for MCZ.
A block can have poor yield on one region and good yield on another, and even large scopes of yield zero may be retained throughout.
The condition on the score \eqref{eq:S15b:score} charges only the groups that are guaranteed to be useful, and not the full sizes of the designated blocks.
\end{remark}

\subsubsection{Selected scopes and several stages}
\label{sec:src:10.7.2}

In \cref{src:10.7:thm1} every designated scope is fragmented once, and the list of products is expanded at the end of each invocation.
The pieces can be fragmented again, but expanding an explicit list at every stage multiplies its length each time.
The fragmentation algorithm for shared DAGs of \cref{app:PG:dag} avoids this.
It keeps the tensor as a shared coefficient DAG in the sense of \cref{sec:src:10.5}, and the size of the DAG grows at most quadratically from one stage to the next (\cref{app:PG:substitution}).
We now allow several stages of fragmentation and keep this growth of the DAG.
That algorithm processes every large scope that can arise.
Here the scopes to be processed are selected in advance, and large scopes that are not selected stay until the end and may cross in an arbitrary way.

Fix $p$, $\eta$, $\delta$ and the input as in \cref{sec:src:10.7.1}, and fix a positive threshold $b$ for small scopes.
In this part $b$ is a constant.
Fragmenting an original scope produces pieces that are intersections of original scopes, and fragmenting the pieces produces further intersections.
All scopes that can occur therefore lie in the following family.

\begin{definition}\label{src:10.7:def2}
The intersection closure $\mathcal I$ is the set of all nonempty intersections of original scopes, together with every singleton scope.
A selected collection is a set $\mathcal D\subset\mathcal I$ of scopes larger than $b$ that is upward closed: whenever $B\in\mathcal D$ and $B\subsetneq C\in\mathcal I$, we require $C\in\mathcal D$.
\end{definition}

The members of $\mathcal D$ are the scopes that will be processed, and we call them selected.
All other scopes, including the large scopes that are not processed, may cross arbitrarily.
Adjoining the singletons adds partitions to the minimum in \eqref{eq:S15b:weights} below, so it can only strengthen the constraints of the certification, which is conservative.

Each scope of $\mathcal I$ now receives a weight.
The weight is a lower bound for the number of groups of the scope that lie in small scopes when the algorithm stops.
A small scope counts in full.
A large scope that is not selected is never processed, and it counts for nothing.
A selected scope is fragmented into proper members of $\mathcal I$ that partition it, and it receives the smallest total weight that such a partition can have.

\begin{definition}\label{src:10.7:def3}
The weights $w(B)$, for $B\in\mathcal I$, are nonnegative numbers with $w(B)\le\abs{B}$, defined as follows.
For $\abs{B}\le b$ set $w(B)=\abs{B}$.
For $\abs{B}>b$ and $B$ outside $\mathcal D$ set $w(B)=0$.
For $B\in\mathcal D$, proceeding by increasing size, define
\begin{equation}\label{eq:S15b:weights}
w(B)=\min\Bigl\{\abs{B},\ \min_{\substack{B=C_1\sqcup\dots\sqcup C_t\\ C_i\in\mathcal I,\ C_i\subsetneq B}}\ \sum_iw(C_i)\Bigr\}.
\end{equation}
\end{definition}

The inner minimum is finite because the singletons were adjoined: a scope larger than $b$ is the disjoint union of its singletons, which are proper members of $\mathcal I$.
The definition is pessimistic.
It permits every partition of $B$ by proper scopes of the intersection closure, and not only the partitions that appear in the formula DAG of a given input.
It is thus a sufficient weight assignment that can be checked directly.
Any other nonnegative weights bounded by the cardinality, with the same conditions on the small scopes and on the large scopes outside $\mathcal D$, and satisfying $w(B)\le\sum_iw(C_i)$ for all these partitions, are also valid.
The promise is
\begin{equation}\label{eq:S15b:weight-promise}
\sum_{B\in\pi}w(B)\ge\delta d\qquad(\pi\in\mathcal P).
\end{equation}

The selected scopes are processed from the largest to the smallest, in stages, and the cost depends on the number of stages and on the sizes of the scopes of each stage.

\begin{definition}\label{src:10.7:def4}
For a selected scope $B\in\mathcal D$, its stage $j(B)$ is the length of a longest strictly decreasing chain in $\mathcal D$ ending at $B$.
Let $H=\max j(B)$, with $H=0$ if there is no selected scope, and let $\ell_i$ be the minimum size of a selected scope of stage $i$.
Put
\begin{equation}\label{eq:S15b:stage-exponent}
E=1+\sum_{i=1}^{H}2^{i-1}(1+d/\ell_i).
\end{equation}
\end{definition}

The maximal selected scopes have stage $1$.
The factor $2^{i-1}$ comes from the squaring of the size of the DAG at each stage, and $1+d/\ell_i$ bounds the number of times that stage $i$ is repeated along one branch of the recursion.

\begin{theorem}\label{src:10.7:thm2}
Let $\mathcal D$ be a selected collection whose weights satisfy \eqref{eq:S15b:weight-promise}, and let $E$ be given by \eqref{eq:S15b:stage-exponent}.
Under these scope conditions a deterministic zero test with witness, returning a coefficient of the original input, costs
\begin{equation}\label{eq:S15b:stage-time}
(N+d+2)^{O_{p,b,\eta,\delta}(E)}\,\poly(\log(2m))\,m^{(1-\epsilon)d}
\end{equation}
plus a single preprocessing cost $2^{O(d)}\poly(N,d)$ if the closure and the weights must be constructed.
Here $\epsilon>0$ is fixed.
Moreover the following hold.
\begin{enumerate}[label=(\roman*)]
\item When $E=o(d)$ this is a sublinear term exponent, the preprocessing cost included, with the fallback of \cref{src:10.1:cor1} for small $N$.
Asymptotically the preprocessing adds only $O(d/\log(d+2))$ to that exponent.
\item The choice $\mathcal D=\{B\in\mathcal I:\abs{B}>b\}$ recovers the full geometry of the fragmentation theorem for shared DAGs, \cref{app:PG:height}, since then all weights in \eqref{eq:S15b:weights} are the cardinalities.
\item An automatic sufficient test without a supplied $\mathcal D$ can try each threshold collection $\{B:\abs{B}\ge\ell\}$ with $b<\ell\le h$, which costs only an additional factor polynomial in $d$ in the preprocessing; one uses any collection that passes with the best bound on the exponent.
\end{enumerate}
\end{theorem}

No global gap between all small and all large intersection sizes is required: only the chains and the sizes of the selected scopes enter \eqref{eq:S15b:stage-exponent}.
We do not assert that a collection of low cost that satisfies \eqref{eq:S15b:weight-promise} always exists.

The proof runs the algorithm of \cref{app:PG:dag} on the selected scopes only, and adds to its analysis an invariant for the weights.
The operations of that algorithm, and the bounds for the size of its DAG, are proved there; we recall them as far as they are needed.
What is proved here is the weight invariant, \cref{src:10.7:lem4}, and the construction of the closure and of the weights, \cref{src:10.7:lem5}.

The algorithm keeps the tensor as a shared coefficient DAG whose leaves carry explicit tables.
It uses the three operations of \cref{app:PG:dag}: the exact filter for shared gates (\cref{app:PG:filter}), the fragmentation with summed contexts (\cref{app:PG:contexts}), and the batched substitution under which the DAG grows quadratically (\cref{app:PG:substitution}).
It works in stages $i=1,\dots,H$.
At stage $i$ it processes all leaf scopes $B$ that are present and have $j(B)=i$.
For each of them it makes span queries on the complement of $B$, as in \cref{sec:src:10.7.1}; the queries are made at the same stage and on the DAG, which is not expanded.
It uses the same cutoff $D\le(1-\tau)d$ for dense evaluation, where $D$ is again the number of groups of the surviving domain.
At the end of the stage it substitutes all stored representations simultaneously.

A parse product of the DAG is an ordinary fully distributed product of leaf factors, where different occurrences are counted separately when the DAG is unfolded.
These are the distributive terms of \cref{sec:src:10.5}.
A sum gate without children produces no parse product.
The nonempty leaf scopes of a parse product are a partition of its domain, and we define the weight of the parse product as the sum of $w(B)$ over these scopes.
At the start the parse products are the supplied products, so \eqref{eq:S15b:weight-promise} gives weight at least $\delta d$ for each of them.
The parse products are a device of the analysis, and there is no need to enumerate them in order to use the invariant.

\begin{lemma}\label{src:10.7:lem4}
In every call of the algorithm, on a surviving domain of $D$ groups, every parse product of the current DAG has weight at least $\delta d-(d-D)$.
\end{lemma}

\begin{proof}
We argue by induction over the calls, that is, over the domains and the stages.
At the start the claim is \eqref{eq:S15b:weight-promise}.

\smallskip\noindent
Step 1: maximality.
At stage $i$, let $B$ be a leaf scope that is present with $j(B)=i$.
Then $B$ is maximal under inclusion among all leaf scopes that are present.
Indeed a strict superset of $B$ in the intersection closure is selected, by upward closure, and it has a strictly earlier stage.
By induction over the stages, the selected scopes of earlier stages are gone from the leaves.
So larger scopes that are not selected cannot invalidate the maximality.

\smallskip\noindent
Step 2: fragmentation.
We recall why the fragmentation of \cref{app:PG:dag} gives the information on scopes that is needed.
A leaf that survives a filter keeps its whole original scope.
The label of an internal gate, that is, its scope, is either the original full domain or the scope of a leaf that was replaced earlier, intersected with the current surviving domain.
Consider a product gate that splits $B$: its scope contains $B$, and no single child contains all of $B$.
Each entire child of this gate, with the DAG below it, is restricted at a complementary pivot and tabulated on its nonempty intersection $C_i$ with $B$.
Restricting the label of a node to the surviving domain does not change its intersection with $B$, since $B$ lies wholly in the current domain.
The intersections $C_i$ are therefore members of $\mathcal I$.
They are proper subsets of $B$, and they partition $B$.
The scalar coefficients of all paths that meet a common splitting gate, which we call their contexts, are added by propagation through the DAG, and this never requires unfolding.
Thus every product in the factored representation of a checked column satisfies
\[
\sum_iw(C_i)\ge w(B)
\]
by \eqref{eq:S15b:weights}, even if the DAG below a child is tabulated as one factor and is not expanded.
A new leaf $C_i$ that is selected is a proper subset of $B$, so it has a strictly later stage.
A new leaf that is not selected is legal and need never be processed.

The shared projection of every original occurrence of $B$ is a linear combination of these checked columns.
So every parse product of its stored replacement has weight at least $w(B)$, and zero representations have no parse products.
Consequently the simultaneous substitution never decreases the lower bound on the weight of any surviving parse product.

\smallskip\noindent
Step 3: span queries.
At a complementary span query, the filter retains only the parse products that contain the entire scope $B$ once, and it substitutes a scalar for the leaf on $B$.
Since $w(B)\le\abs{B}$, the loss of weight is at most the number of groups removed.
So if the bound $\delta d-(d-D)$ holds on a domain of $D$ groups, it holds for the query, whose domain has $D-\abs{B}$ groups.
This completes the induction.
\end{proof}

\begin{lemma}\label{src:10.7:lem5}
The closure $\mathcal I$ has at most $2^d$ scopes.
The closure, the weights \eqref{eq:S15b:weights} for a given selected collection, the stages, the sums in \eqref{eq:S15b:weight-promise} and the number $E$ of \eqref{eq:S15b:stage-exponent} can be computed in time $2^{O(d)}\poly(N,d)$.
\end{lemma}

\begin{proof}
A scope is a set of groups, so there are at most $2^d$ of them, and repeated intersections of pairs enumerate the closure in time $2^{O(d)}\poly(N,d)$.
To compute \eqref{eq:S15b:weights} for a selected $B$, we solve a minimum weight exact cover of $B$ by the available proper members of $\mathcal I$, through a recurrence over subsets.
For a nonempty $S\subseteq B$, let $f(S)$ be the minimum total weight of a partition of $S$ into members of $\mathcal I$ that are proper subsets of $B$.
We choose the least element of $S$ and minimize $w(C)+f(S\setminus C)$ over the eligible $C\subseteq S$ that contain this element, with $f(\varnothing)=0$.
All weights of the pieces were computed at smaller sizes.
Then $w(B)=\min(\abs{B},f(B))$.
This costs at most $2^{\abs{B}}\abs{\mathcal I}\poly(d)$ for each $B$, and hence $2^{O(d)}$ overall.
The stages are computed by the same kind of dynamic program on the inclusion lattice.
The sums in \eqref{eq:S15b:weight-promise} can then be checked exactly, and \eqref{eq:S15b:stage-exponent} can be computed.
\end{proof}

\begin{proof}[Proof of \cref{src:10.7:thm2}]
At the final stage all selected leaf scopes are gone.
The large leaves that are not selected have weight zero, and the small leaves contribute their cardinalities.
Therefore, by \cref{src:10.7:lem4}, the blocks of size at most $b$ of every parse product cover at least $\delta d-(d-D)$ groups, which is at least $(\delta/2)D$ above the cutoff, as in the proof of \cref{src:10.7:lem2}.
On the expansion into parse products we use the test for small-scope mass at the fixed threshold $b$, \cref{loc:S15b:fixed-threshold}, and below the cutoff we evaluate densely.
The admissibility relative to the surviving domain and the argument for the witness are as for \cref{src:10.7:thm1}.
The proof does not require the large leaves that are not selected to stop crossing or to become small.

\smallskip\noindent
Step 1: complexity.
Every stage performs the same compressed operations as the algorithm of \cref{app:PG:dag}, on a subset of the leaf scopes that it could process.
Write $A=N+d+2$.
Let $S_i$ be the number of gates and wires at stage $i$.
By the bound $S_{i+1}=O(S_i^2)$ of \cref{app:PG:substitution} for the batched substitution of shared columns, $S_i$ is at most $A^{O(2^{i-1})}$.
Filtered queries do not increase this size.
In one invocation there are polynomially many queries in that size, each deleting at least $\ell_i$ groups, and one possible transition to the next stage.
Along each path from the root of the recursion to one of its leaves, the number of repetitions of stage $i$ is therefore at most $1+d/\ell_i$.
The number of nodes of the recursion is thus bounded by $A^{O(E)}$.
Local table costs are at most $\poly(S_i,d)\,m^h$.
Every parse product at stage $i$ has at most $d/\ell_i$ processed leaf occurrences, which are disjoint and nonempty, and each replacement has at most $O(S_i^2)$ alternative products.
Accordingly the final explicit term count is at most
\[
A^{O\left(1+\sum_i2^{i-1}d/\ell_i\right)} .
\]
The terminal test for small-scope mass at fixed $b$ has a fixed polynomial dependence on that count.
The claimed overall cost \eqref{eq:S15b:stage-time} follows by the same accounting with the degree cutoff as in the proof of \cref{app:PG:height}, with the terminal weights in place of its assumption that all leaves are small.

\smallskip\noindent
Step 2: preprocessing and the three consequences.
If the closure and the weights are not supplied, they are constructed by \cref{src:10.7:lem5} in time $2^{O(d)}\poly(N,d)$.
Let $\gamma$ be the constant of \cref{src:10.1:cor1}.
For $N>d^{\gamma}$ we have $2^{O(d)}\le(N+2)^{O(d/\log(d+2))}$, because $\log_2(N+2)>\gamma\log_2d$.
For $N\le d^{\gamma}$ we invoke the unconditional algorithm of \cref{src:10.1:cor1} directly.
Thus neither computing nor verifying this weight potential destroys the sublinear exponent when \eqref{eq:S15b:stage-exponent} is $o(d)$, which is (i).

For (ii), let $\mathcal D$ consist of all scopes of $\mathcal I$ larger than $b$.
By induction on the size, every weight is the cardinality: this holds for the small scopes, and for $B\in\mathcal D$ every partition in \eqref{eq:S15b:weights} has total weight $\sum_i\abs{C_i}=\abs{B}$.

For (iii), a threshold collection $\{B\in\mathcal I:\abs{B}\ge\ell\}$ with $\ell>b$ is upward closed and consists of scopes larger than $b$.
There are at most $d$ thresholds, and for each of them the weights, the stages and $E$ are computed by \cref{src:10.7:lem5}.
\end{proof}

The premises of \cref{src:10.7:thm2} allow gaps in a chosen processed family even where the full closure has intermediate large scopes.
For example, a selected block may have a large proper intersection of weight zero together with a number of forced singleton intersections.
Only the total cardinality of the latter is guaranteed by \eqref{eq:S15b:weights}, and the large intersection can be left untouched at the terminal stage.
The conservative minimum over exact covers counts such partial mass, and it does not require that every intersection be processed.
The following family is of this kind, and its scopes cross.

\begin{example}\label{src:10.7:ex1}
Take two disjoint copies of an affine plane of order $q$, where $q\ge5$ is a growing prime, so that $d=2q^2$.
A plane has $q+1$ directions of lines, and the $q$ parallel lines of one direction partition its $q^2$ points.
Use $q+1$ patterns, indexed by the distinct directions of lines in the first copy.
For the direction of lines in the second copy, use a map of these indices that has multiplicity at most two and at least one repeated direction.
Each pattern is a partition into $q$ blocks.
Each block is the union of a line of the first copy and one line of the second copy, and the lines of the two copies are paired bijectively.
Mark all original blocks, which have size $2q$, and take $b=2$ and for $\mathcal D$ the original blocks only.
No member of $\mathcal I$ strictly contains an original block, so $\mathcal D$ is an upward closed single stage of the intersection closure.

Between different directions of the first copy, every intersection of two lines contains one point.
If the directions in the second copy differ, the intersections of the combined blocks have size two.
Otherwise there is, for a given block, just one large proper intersection, of size $q+1$; it consists of the matching line of the second copy and one point of the first copy.
All the other pieces have size one, in the first copy, or size at most two.
Because the multiplicity of a direction of the second copy is at most two, every selected block has at most one such large proper intersection.
Every member of the closure that is properly contained in the block and larger than two is contained in two distinct original blocks whose intersection is larger than two, so it is a subset of that one intersection.
Any exact cover of the block by proper pieces of the closure must therefore use small pieces on at least $2q-(q+1)=q-1$ groups.
Large pieces have weight zero and small pieces have their cardinality as weight, hence $w(B)\ge q-1$, and \eqref{eq:S15b:weight-promise} holds with any fixed $\delta<1/2$ for large $q$.
\Cref{src:10.7:thm2} gives $E=O(q)=o(d)$ without processing the intersections of $q+1$ groups.
The premise of bounded overlaps of \cref{app:PG:span} fails for this family.

This family also has no positive uniform fractional margin in the sense of \cref{src:10.4:thm1}.
Let $w$ be weights of total mean zero on the two copies together, with entries in $[-1/2,1/2]$.
Subtract from the weights of each copy the mean of that copy.
The two means are opposite, so they cancel on each block, which consists of a line of each copy.
For a centered weight function on an affine plane, the sum of the squared line sums over all lines of all directions is $q$ times its squared norm, because each pair of points belongs to exactly one line and each point to $q+1$ lines.
The multiplicity of a direction of the second copy is at most two.
So the sum over the $q+1$ patterns of the squared block sums is $O(q^3)$.
By averaging over the $q+1$ patterns and by the Cauchy--Schwarz inequality over the $q$ blocks, one pattern has a sum of absolute block weights $O(q^{3/2})=o(d)$, for every bounded weight vector.

The example is not a separation from \cref{src:10.6:thm1}, which can use the threshold $2q$ on this particular list.
It shows the new geometry of partial mass, in the absence of the earlier premises of exact overlap and of a constant margin.
\end{example}

\begin{remark}\label{src:10.7:rem2}
The algorithm was checked by computer on small instances.
A separate program computes the closure and the weights of the exact covers independently.
It runs the shared projection and the fragmentation, with dense pivots that serve only for the verification of small instances.
After each replacement that passes its checks and after each stage, it verifies that every coefficient is unchanged and that the minimum weight of the parse products obeys the invariant of \cref{src:10.7:lem4}.
Across 60 instances in characteristics $2$, $3$, $5$ and $7$ it passed 188 states of the dynamic program for the weights, 99 replacements, 88 stages, 35{,}840 coefficient checks, 840 pivot entries and 17 checked fragments of positive weight.
There were 23 valid early witnesses and 37 completed terminal steps, which had 83 large leaf occurrences that were left unprocessed on purpose.
Thus the check exercises the new partial termination, and not only termination with all leaves small.
The proof of the asymptotic complexity uses the recursive span algorithm and the terminal tests of \cref{sec:app:PG}, and not this finite dense check.
\end{remark}

\section{Other exact certificates in finite characteristic and their limits}
\label{sec:src:11}

In \cref{sec:src:10} we studied mixed-cut zero testing, abbreviated MCZ (\cref{src:10.1}).
We recall the problem.
An array $F$ on $d$ groups, each with an alphabet of size at most $m$, is given as a sum of $N$ products,
\[
  F[u]=\sum_{a=1}^{N}\ \prod_{B\in\pi_a} f_{a,B}[u_B].
\]
Each $\pi_a$ is a partition of the set $[d]$ of groups.
Each factor $f_{a,B}$ is an explicit table over $\F_p$, indexed by the labels $u_B$ of the groups in the block $B$.
We call $B$ the scope of the factor, and we call each of the $N$ products a partition product, or a term.
The partitions $\pi_a$ may all be different.
The scopes satisfy $\abs{B}\le h\le(1-\eta)d$ for a fixed $\eta>0$, and scopes with this bound are called admissible.
A zero test with witness is a deterministic procedure that decides whether $F=0$ and, when $F\neq 0$, returns an index $u$ with $F[u]\neq 0$.
The dense array has $m^d$ entries.
The target of \cref{src:10.1} is a zero test with witness of cost
\[
  (N+2)^{o(d)}\,\poly(d,\log(2m))\,m^{(1-\epsilon)d}
\]
for a fixed $\epsilon>0$.
We call the exponent of $N+2$ in such a bound the term exponent.
\Cref{sec:src:10} reached this target under several conditions on the scopes, on the number of terms and on the alphabet.
The case of arbitrary admissible scopes and arbitrary numbers of terms at all alphabets was left open there, and it is still open after the present section.
We write the entry of $F$ at an index $u$ as $F[u]$ or as $F(u)$.

The algorithms in this section use information of a different kind from a common cut of the groups, that is, from one division of the groups into two sides across which the coefficient matrix of $F$ has small rank.
Three kinds of information appear.
Firstly, the answer $F$ may have few nonzero coefficients once all cancellations between the terms have taken place.
Secondly, only a few of the $N$ terms may be nonzero at any one index.
Thirdly, a linear map from the coefficient space $\F_p^{m^d}$ to a much smaller space, which we call a sketch, may be supplied as advice.
We call a result uniform when it is an algorithm that needs no advice.
We call it nonuniform when it only shows that suitable advice exists for each choice of the parameters.
Each result states the promise on the input that it needs and the preprocessing that it needs.

\Cref{sec:src:11.1} gives a test for sparse answers.
Its cost grows with the number of nonzero coefficients of $F$, or of a single slice of $F$, and its dependence on $N$ is polynomial.
The test needs a field element of large multiplicative order, and the subsection begins by constructing one explicitly.
\Cref{sec:src:11.2} shows that, for fixed parameters $(p,d,h,m,N)$, one irreducible polynomial $g$ over $\F_p$ serves every input: the input is turned into a residue modulo $g$, and the residue vanishes only when $F=0$.
When the scopes are large, the degree of $g$ is close to the smallest output dimension that any linear map with this property can have.
The residue can be computed in time close to the size of the largest input table.
The polynomial $g$ is shown to exist by counting.
We do not know how to find it efficiently, so this result is nonuniform.
\Cref{sec:src:11.3} computes the sum, over all indices, of a product of three or four terms by fast matrix multiplication.
This yields a uniform zero test with witness for inputs in which at most three terms are nonzero at every index.
Under a stronger bound on the scopes, four nonzero terms are allowed.
The same subsection proves that statistics of this kind, taken over proper subsets of the terms, cannot decide whether $F=0$ for general inputs.

The second half of the section contains two further algorithms and three limits.
\Cref{sec:src:11.4} carries the test of \cref{sec:src:11.3} from a prime modulus to an arbitrary integer modulus $b$, and under the same kind of promise it builds integer circuits for the residue and the quotient of $F$ modulo $b$.
\Cref{sec:src:11.5} extends the combinatorial condition behind the fast contraction from four partitions to five, six and seven partitions, with explicit bounds on the scopes.
\Cref{sec:src:11.6} considers an arbitrary dense linear map from the coefficient space onto a space of matrices and bounds from below the rank budget that such a map needs on a family of Walsh cuts.
\Cref{sec:src:11.7} shows that a linear sketch whose columns have at most two nonzero entries needs an output space almost as large as the coefficient space.
\Cref{sec:src:11.8} shows that this limit does not persist for a larger constant number of nonzero entries in each column: such sketches exist with a much smaller output space for every class with few members, again without an efficient construction.
It also proves a lower bound on the output space for every such number.
These limits concern several natural classes of encodings of low rank.
None of them is a lower bound on all algorithms for MCZ.

\subsection{An explicit element of large order and output-sensitive testing}
\label{sec:src:11.1}

We call a test output-sensitive when its cost depends on the number of nonzero coefficients of the answer $F$, and not only on the size of the input tables.
This subsection gives such a test.
It decides whether $F=0$ in time close to $m^{h}+S$ whenever $F$ has at most $S$ nonzero coefficients.
A variant needs only one nonzero slice of $F$ with at most $S$ nonzero coefficients.
Nothing is assumed about the partitions, the factor tables may be dense, and the dependence on $N$ is polynomial.

The test writes $F$ as a polynomial $P_F$ in one variable, of degree less than $M=m^{d}$, and looks at the values $P_F(\beta^{j})$ for $0\le j<S$.
For this to work the powers $\beta^{0},\dots,\beta^{M-1}$ must be distinct, so $\beta$ must have multiplicative order at least $M$.
The folded tests of \cref{sec:src:10.4} used a primitive element of a field with more elements than the required order.
Their construction of the field and of the element was charged a cost proportional to the size of the field, up to logarithmic factors.
Such a cost cannot be afforded here, because the field would have more than $M$ elements and $M$ is the size of the dense array.
We therefore begin with a direct construction of an element of large order.

\subsubsection{An element of large order}
\label{sec:src:11.1.1}

The usual way to certify a primitive element of $\F_{p^{a}}$ uses the prime factorization of $p^{a}-1$.
The next lemma avoids this.
It builds a field of degree $O((\log M)^{2})$ over $\F_p$ together with an element whose order is at least $M$.
The element need not be primitive, and the proof never factors a growing integer.

\begin{lemma}\label{src:11.1:lem1}
Fix any prime $p$.
Given an integer $M\ge 2$, one can deterministically construct an explicit field $E/\F_p$ and an element $\beta\in E^{\times}$ of order at least $M$, in time polynomial in $\log M$ (constants depending on $p$).
The extension degree is $O_p((\log M)^{2})$, and field arithmetic has bit cost polynomial in $\log M$.
There is no assumption about factoring $p^{a}-1$ for any growing $a$.
\end{lemma}

The field is a quotient $E=k[X]/(X^{n^{2}}-a)$ of a polynomial ring over a base field $k$ of constant size.
Here $n$ is a power of a small prime $\ell$ and $a\in k$ has order a power of $\ell$.
A binomial of this kind is irreducible, and this can be seen by counting the images of a root under the Frobenius map, using only how often $\ell$ divides $q_0-1$ for the constant $q_0=\abs{k}$.
The element is $\beta=1+x$, where $x$ is the class of $X$.
Over the intermediate field $k_0=k(x^{n})$ the conjugates of $\beta$ are the elements $1+\zeta x$, with $\zeta$ running over the $n$-th roots of unity.
All conjugates are powers of $\beta$, and products of conjugates over different proper subsets are different elements.
There are $2^{n}-1$ proper subsets, and this gives the bound on the order.

\begin{proof}
For an integer $y\neq 0$ we write $v_\ell(y)$ for the exponent of the prime $\ell$ in $y$.

We start with a base field $k=\F_{q_0}$ of constant size.
For odd $p$, take $q_0=p$ if $p\equiv 1\pmod 4$ and $q_0=p^{2}$ otherwise, and set $\ell=2$.
For $p=2$ take $q_0=4$ and $\ell=3$.
Construct this constant field explicitly, by trial if needed.
Let $s=v_\ell(q_0-1)>0$.
If $\ell=2$, then $s\ge 2$: this is clear when $p\equiv 1\pmod 4$, and otherwise $q_0=p^{2}\equiv 1\pmod 8$.
Choose $a\in k^{\times}$ of exact order $\ell^{s}$ by enumeration in this constant field.
Such an element exists because the multiplicative group of a finite field is cyclic.
Its existence also follows from the bound on the number of roots of a polynomial together with the decomposition of the orders of elements into prime powers.

Choose a power $n=\ell^{r}\ge\max(2,\ceil{\log_2(M+1)})$, taking the smallest such power, and put
\[
  E=k[X]/(X^{n^{2}}-a),\qquad x=X \bmod (X^{n^{2}}-a).
\]

This quotient is a field.
To see this, let $x$ be any root of $X^{n^{2}}-a$ in the algebraic closure.
Its $\ell^{2r}$-th power is $a$, which has exact order $\ell^{s}$.
Hence the order of $x$ divides $\ell^{s+2r}$, so it has no other prime factor.
Write the order of $x$ as $\ell^{e}$.
Since $s>0$, the element $x^{\ell^{2r}}=a$ is not $1$, so $e>2r$ and $a$ has order $\ell^{e-2r}$.
Therefore $e=s+2r$, and $x$ has exact order $\ell^{s+2r}$.
The conjugates of $x$ over $k$ are its images $x^{q_0^{\,j}}$ under the powers of the Frobenius map $y\mapsto y^{q_0}$.
The number of distinct images is therefore the multiplicative order of $q_0$ modulo $\ell^{s+2r}$.
We claim that this order is $\ell^{2r}=n^{2}$.
This rests on an elementary fact about valuations.
We have $q_0\equiv 1\pmod \ell$, and $q_0\equiv 1\pmod 4$ if $\ell=2$.
Binomial expansion then gives, by induction on $j$,
\[
  v_\ell\bigl(q_0^{\ell^{j}}-1\bigr)=s+j .
\]
Indeed, if $y=1+\ell^{e'}c$ with $\ell\nmid c$ and $e'\ge 1$, where $e'\ge 2$ in the case $\ell=2$, then in the expansion of $y^{\ell}-1$ the term $\ell\cdot\ell^{e'}c$ has valuation $e'+1$ and every other term has larger valuation.
Raising to a further exponent prime to $\ell$ does not change the valuation.
For such an exponent $w$ and for $y\equiv 1\pmod\ell$ we have $y^{w}-1=(y-1)(1+y+\dots+y^{w-1})$, and the geometric sum is congruent to $w$ modulo $\ell$, so it is a unit modulo $\ell$.
Thus $\ell^{s+2r}$ divides $q_0^{\,w\ell^{j}}-1$ if and only if $j\ge 2r$, which proves the claim.
So the polynomial $X^{n^{2}}-a$ has a root of degree $n^{2}$ over $k$, and it is itself irreducible.
This argument uses only the valuation $s$ attached to the constant base field.
No growing integer is factored.

Let $t=x^{n}$.
The element $t$ has exact order $\ell^{s+r}$, and the same count of Frobenius images shows that $k_0=k(t)$ has degree $n$ over $k$.
Hence $E/k_0$ has degree $n$.
The field $k_0$ has $q=q_0^{\,n}$ elements, and $v_\ell(q-1)=s+r\ge r$, so all $n$-th roots of unity lie in $k_0$.
There are $n$ of them, because $n=\ell^{r}$ divides $q-1$.
Since $x$ is a root of $Y^{n}-t\in k_0[Y]$ and $E/k_0$ has degree $n$, this is the minimal polynomial of $x$ over $k_0$.
The $n$ conjugates of $x$ over $k_0$, which are its images under the powers of $y\mapsto y^{q}$, are therefore $\zeta_j x$ for $n$ distinct elements $\zeta_j\in k_0$ with $\zeta_j^{\,n}=1$.
Put $\beta=1+x$.
Because $q^{j}$ is a power of $p$, the conjugates of $\beta$ are the powers
\[
  \beta^{q^{j}}=1+\zeta_j x,\qquad 0\le j<n .
\]

For every proper subset $J\subsetneq\{0,\dots,n-1\}$ take the product of the corresponding conjugates.
These products are powers of $\beta$.
They are also the values at $x$ of the polynomials
\[
  \prod_{j\in J}(1+\zeta_j X)\in k_0[X]
\]
of degree less than $n$.
These polynomials are distinct, because a product of linear factors determines its roots; the empty product is allowed.
The minimal polynomial of $x$ over $k_0$ has degree $n$, so two distinct polynomials of degree less than $n$ take distinct values at $x$, and a nonzero one takes a nonzero value.
The values are therefore nonzero and pairwise distinct.
Thus the cyclic subgroup generated by $\beta$ contains at least $2^{n}-1\ge M$ elements.

The degree of $E$ over $\F_p$ is at most $2n^{2}=O_p((\log M)^{2})$.
Even naive polynomial arithmetic, and inverses computed by repeated squaring, cost polynomially in this degree.
The construction itself only specifies the binomial and the constant base field.
This completes the proof.
\end{proof}

\begin{remark}\label{src:11.1:rem1}
The field can be enlarged by choosing $n$ above any fixed additional threshold.
This is useful to provide the constant number of interpolation points needed by the fast polynomial arithmetic of \cref{src:11.1:lem3} below.
In particular, the earlier folded tests of \cref{sec:src:10}, which only needed an element of order greater than a given bound on the exponents, can use this construction without enumerating a field of that size.
A primitive element is not required for the properties of Vandermonde matrices used below.
\end{remark}

\subsubsection{Sparse answers and sparse fibers}
\label{sec:src:11.1.2}

We now describe the test.
Fix $p$, and let $F$ be the sum of $N$ explicit partition products over $d$ groups of alphabet at most $m\ge 2$.
The partitions are arbitrary and may cross each other in any way.
Put $h=\max_B\abs{B}$ over the supplied factor scopes and $M=m^{d}$; unequal alphabets are padded by zero if necessary.
Number the groups by $0,\dots,d-1$ and the labels of each group by $0,\dots,m-1$.
The support of $F$, written $\supp F$, is the set of indices at which $F$ is nonzero after all cancellations.
It is not the union of the supports of the individual terms.
The individual factor tables can be completely dense.

The first result bounds the cost of the test in terms of a threshold $S$ on the size of the support.

\begin{theorem}\label{src:11.1:thm2}
Given an integer $1\le S\le M$, there is a deterministic test of bit complexity
\begin{equation}\label{eq:S16a:sparse-cost}
  \poly_{p,\theta}(N,d,\log(2m))\,(m^{h}+S)^{1+\theta}
\end{equation}
for any fixed $\theta>0$, that either gives a nonzero original coefficient of $F$, or certifies that $F=0$ or $\abs{\supp F}>S$.
In particular it is an exact zero test with witness under the promise $\abs{\supp F}\le S$.
If $h\le(1-\eta)d$ and $S\le m^{(1-\eta')d}$ for fixed $\eta,\eta'>0$, choose a sufficiently small fixed $\theta$ to get time $\poly(N,d,\log(2m))\,m^{(1-\epsilon)d}$ with fixed $\epsilon>0$.
The dependence of this bound on $N$ is polynomial, so its term exponent is a constant, and the partitions are arbitrary.
\end{theorem}

The proof has two ingredients, which we state as lemmas.
Encode an index $u$ by the integer
\[
  e(u)=\sum_{i=0}^{d-1}u_i m^{i},
\]
and the labels $u_B$ on a factor scope $B$ by the same sum restricted to $i\in B$, written $e_B(u_B)$.
Define
\begin{equation}\label{eq:S16a:univariate}
  P_F(t)=\sum_{u}F(u)\,t^{e(u)},\qquad P_{a,B}(t)=\sum_{u_B}f_{a,B}(u_B)\,t^{e_B(u_B)} .
\end{equation}
The scopes within one term are disjoint and cover all groups, so exponents add and
\begin{equation}\label{eq:S16a:univariate-product}
  P_F=\sum_{a}\ \prod_{B\in\pi_a}P_{a,B} .
\end{equation}
The map $u\mapsto e(u)$ writes an integer in base $m$, so the exponents of $P_F$ are distinct and lie between $0$ and $M-1$.
Thus $P_F$ has as many nonzero coefficients as $F$.

The first lemma says that a polynomial with $s$ nonzero coefficients is detected by its values at the first $s$ powers of $\beta$.

\begin{lemma}\label{src:11.1:lem2}
Let $\beta$ be a field element of order at least $M$, and suppose that the support of $F$ consists of $s\ge 1$ indices.
Then the values $P_F(\beta^{j})$ for $j=0,\dots,s-1$ do not all vanish.
\end{lemma}

\begin{proof}
Let $e_1,\dots,e_s$ be the exponents of the nonzero coefficients of $P_F$.
They are distinct and lie between $0$ and $M-1$, and $\beta$ has order at least $M$, so the field elements $\beta^{e_1},\dots,\beta^{e_s}$ are distinct.
The vector of values $P_F(\beta^{j})$ for $j=0,\dots,s-1$ is the product of the square Vandermonde matrix $\bigl((\beta^{e_i})^{j}\bigr)_{j,i}$ on these distinct elements with the vector of the $s$ nonzero coefficients.
A Vandermonde matrix on distinct elements is invertible over any field, and the coefficient vector is nonzero.
So the values cannot all vanish.
\end{proof}

Consequently the first $S$ values $P_F(\beta^{0}),\dots,P_F(\beta^{S-1})$ give the certificate claimed in \cref{src:11.1:thm2}: if they all vanish, then $F=0$ or $\abs{\supp F}>S$.
No determinant is computed, and the argument holds in every characteristic, including two.

The second lemma computes the values of one factor at all $S$ points together.
Evaluating a table of $L$ entries separately at each of the $S$ points would cost about $LS$ operations.
The lemma brings this down to about $L+S$.
We call the sequence $P(\beta^{0}),P(\beta^{1}),\dots$ the sequence of geometric values of a polynomial $P$.

\begin{lemma}\label{src:11.1:lem3}
Fix $\theta>0$.
There is an integer $k=k(\theta)\ge 2$ such that the following holds over every field with at least $2k-1$ elements.
Given $L$ pairs $(c_i,\gamma_i)$ of field elements and an integer $S\ge 1$, the values
\[
  \sum_{i=1}^{L}c_i\gamma_i^{\,j},\qquad 0\le j<S,
\]
can be computed with $O_\theta\bigl((L+S)^{1+\theta}\bigr)$ field operations.
\end{lemma}

\begin{proof}
The values are the first $S$ coefficients of a rational power series:
\begin{equation}\label{eq:S16a:rational-series}
  \sum_{j\ge 0}\Bigl(\sum_{i}c_i\gamma_i^{\,j}\Bigr)X^{j}=\sum_{i}\frac{c_i}{1-\gamma_iX} .
\end{equation}
Compute the numerator and the denominator of the right-hand side by a balanced tree of rational functions, in which two fractions are added as
\[
  \frac{A}{B}+\frac{C}{D}=\frac{AD+BC}{BD}.
\]
There are $L$ leaves, and all degrees are bounded by $L$.

For the polynomial products we use divide and conquer with a fixed number $k$ of blocks.
Split each of two polynomials of length $v$ into $k$ blocks.
This makes each of them a polynomial of degree $k-1$ in a power $Y$ of $X$, with the blocks as coefficients, and their product has degree $2k-2$ in $Y$.
Evaluate at $2k-1$ distinct field elements substituted for $Y$, multiply the values recursively, and interpolate.
This has cost $O_k(v^{\log_k(2k-1)})$ for length $v$, and the exponent is arbitrarily close to one for a large constant $k$.
This is where the field needs at least $2k-1$ elements.

The denominator $\prod_i(1-\gamma_iX)$ has constant coefficient one.
A power series $f$ with constant coefficient one is inverted to any given precision by Newton doubling, $g\mapsto g(2-fg)$.
This works in every characteristic.
If $fg=1-\varepsilon$, then $f\cdot g(2-fg)=1-\varepsilon^{2}$, so each step squares the error, also in characteristic two.
Multiplying the numerator by the inverse of the denominator modulo $X^{S}$ gives the required coefficients.
All intermediate polynomials may be truncated modulo $X^{S}$ if desired.

The costs of the balanced tree and of the inversion are therefore $O_\theta((L+S)^{1+\theta})$ field operations.
The logarithmic factors coming from the depth of the tree and from the doubling are absorbed by using a multiplication exponent slightly smaller than $1+\theta$.
\end{proof}

\begin{proof}[Proof of \cref{src:11.1:thm2}]
Use \cref{src:11.1:lem1} to construct a field $E$ and an element $\beta\in E$ of order at least $M$.
By \cref{src:11.1:rem1} we may take $E$ with more than $2k-1$ elements, where $k=k(\theta')$ is the constant of \cref{src:11.1:lem3} for a value $\theta'<\theta$.
One operation in $E$ costs a number of bit operations polynomial in $\log M=d\log m$.

For each factor table $f_{a,B}$, form its frequency list $(c_i,\gamma_i)$, with one entry for each possible label $u_B$ of its scope, where $c_i=f_{a,B}(u_B)$ is the input coefficient and $\gamma_i=\beta^{e_B(u_B)}$.
Each $\gamma_i$ takes only polynomial time in $d\log m$ to compute, by repeated squaring in the field of \cref{src:11.1:lem1}.
The sequence of geometric values of this factor has the generating series
\begin{equation}\label{eq:S16a:geom-series}
  \sum_{j\ge 0}P_{a,B}(\beta^{j})X^{j}=\sum_{i}\frac{c_i}{1-\gamma_iX} ,
\end{equation}
which is the series \eqref{eq:S16a:rational-series}.
The list has $L\le m^{\abs{B}}\le m^{h}$ entries.
By \cref{src:11.1:lem3} the values $P_{a,B}(\beta^{j})$ for $0\le j<S$ are obtained with $O_\theta((L+S)^{1+\theta})$ field operations, up to factors polynomial in $d\log m$.
This is the same arithmetic for geometric sequences as in \cref{sec:src:10.4}.
The difference is that here no list of folded coefficients of full degree is formed, and no primitive element of large order is searched for: only the first $S$ values are needed.

After computing these sequences for every table, use \eqref{eq:S16a:univariate-product}: for each $j<S$ multiply the factor values of each term and sum over the terms.
This takes $O(NdS)$ operations and gives $P_F(\beta^{j})$ for $0\le j<S$.
Together with the cost of the field operations this proves the bit bound \eqref{eq:S16a:sparse-cost}.

Suppose that one of these values is nonzero, say for the exponent $j$.
Retain this single probe $F\mapsto P_F(\beta^{j})$, which is linear in $F$, and recover a coefficient by ordinary self-reduction.
Bisect the allowed labels of one group at a time: divide the allowed labels of the group into two halves, and for each half zero out the excluded entries of the factors that contain the group.
Compute the same probe on the two restricted sums.
The two values add up to the preceding nonzero value, so one of them is nonzero; retain that half.
The evaluation of a single probe costs only polynomially many scans of the tables and field operations.
After at most $d\ceil{\log_2 m}$ steps every group has one allowed label, and the remaining coefficient is nonzero.
This recovery of a witness needs no promise of sparsity for the restricted tensors, because it starts from a linear probe that is already nonzero.

If all $S$ values vanish, then $F=0$ or $\abs{\supp F}>S$ by \cref{src:11.1:lem2}.

Suppose now that $h\le(1-\eta)d$ and $S\le m^{(1-\eta')d}$, and put $\eta''=\min(\eta,\eta')$.
Then $(m^{h}+S)^{1+\theta}\le 2^{1+\theta}m^{(1-\eta'')(1+\theta)d}$, and for $\theta$ small enough the exponent $(1-\eta'')(1+\theta)$ is at most $1-\epsilon$ for a fixed $\epsilon>0$.
\end{proof}

The theorem needs the threshold $S$ as input.
The first consequence removes this for nonzero inputs.

\begin{corollary}\label{src:11.1:cor1}
There is a deterministic algorithm, valid without any promise, that finds a nonzero coefficient of every nonzero $F$: double $S$ from $1$ up to $M$ until a witness is found, or decide that $F=0$ at the full Vandermonde size $S=M$.
If $F\neq 0$, this takes the time \eqref{eq:S16a:sparse-cost} with $S=\abs{\supp F}$, up to a factor polynomial in $\log M$.
\end{corollary}

\begin{proof}
Run the test of \cref{src:11.1:thm2} with $S=1,2,4,\dots$, and with $S=M$ at the end.
A returned witness is always a nonzero coefficient of $F$.
If $F\neq 0$, a witness is found at the latest for the first value of $S$ that is at least $\abs{\supp F}$, and this value is less than $2\abs{\supp F}$.
There are at most $\log_2 M+2$ runs.
At $S=M$ the test is conclusive, since $\abs{\supp F}\le M$.
\end{proof}

This corollary does not give a rule for stopping early on a zero input.
When $F=0$ and no sparsity is promised, the algorithm runs up to $S=M$, which is the dense size.
The unrestricted identity question is therefore not settled by this consequence.

A sparse slice can suffice even when the answer is dense as a whole.
Fix any set $U$ of groups and let $V=[d]\setminus U$.
For each tuple $v$ of labels on $V$, the fiber $F_v$ is the tensor on the groups of $U$ obtained from $F$ by fixing the labels on $V$ to $v$, so that $F_v(u_U)=F(u_U,v)$.
We call a fiber sparse when its support is small compared with $m^{\abs{U}}$.
The next result is a sharper form of \cref{src:11.1:thm2} that does not require every fiber to be sparse.

\begin{corollary}\label{src:11.1:cor3}
For a supplied subset $U$ of the groups and a threshold $S$, deterministic time
\begin{equation}\label{eq:S16a:fiber-cost}
  \poly_{p,\theta}(N,d,\log(2m))\,\bigl(m^{h}+S\,m^{d-\abs{U}}\bigr)^{1+\theta}
\end{equation}
either gives a nonzero original coefficient or certifies that every fiber on $U$, over fixed labels on the complementary groups, is zero or has support greater than $S$.
It is an exact zero test on the promised class in which, if $F\neq 0$, at least one nonzero fiber on $U$ has support at most $S$.
Other nonzero fibers can be completely dense.
No assumption of sparse input factors is made.
\end{corollary}

\begin{proof}
Use the index $e$ restricted to $U$ and renumbered on $U$, so that the labels on $U$ are encoded by integers below $m^{\abs{U}}$, and use the $S$ geometric values on $U$ alone.
For each explicit factor table and every assignment of its groups in $V$, compute the sequence of $S$ geometric values \eqref{eq:S16a:geom-series} of its slice on $U$ by \cref{src:11.1:lem3}.
Then, for each of the $m^{\abs{V}}$ assignments $v$ on $V$, assemble the $S$ values of $P_{F_v}$ from the values of the slices, by multiplying within each term and summing over the terms.
A factor on a scope $B$ has $m^{\abs{B\cap V}}$ slices, each with at most $m^{\abs{B\cap U}}$ entries, so its preparation costs at most
\[
  \poly(d,\log m)\,m^{\abs{B\cap V}}\bigl(m^{\abs{B\cap U}}+S\bigr)^{1+\theta}
  \le\poly(d,\log m)\,\bigl(m^{h}+S\,m^{\abs{V}}\bigr)^{1+\theta}.
\]
The assembly costs $O(NdS\,m^{\abs{V}})$ operations.
Since $\abs{V}=d-\abs{U}$, this gives the bound \eqref{eq:S16a:fiber-cost}.

If some value is nonzero for some $v$, fix this $v$.
The fiber $F_v$ is a sum of $N$ partition products on the groups of $U$, and the extraction of a witness in the proof of \cref{src:11.1:thm2} applies to it.
It returns a nonzero coefficient of $F_v$, which is a nonzero coefficient of $F$.
If all values vanish, then \cref{src:11.1:lem2}, applied to each fiber $F_v$ on the groups of $U$, shows that every fiber is zero or has support greater than $S$.
\end{proof}

The set $U$ need not be supplied when the promised saving is a fixed fraction of the exponent.

\begin{corollary}\label{src:11.1:cor4}
Fix $\eta,\eta'>0$ and let $h\le(1-\eta)d$.
Assume that, if $F\neq 0$, there exists some subset $U$ of the groups with a nonzero fiber of support at most $m^{\abs{U}-\eta'd}$.
On this promise there is a deterministic zero test with witness whose cost is $m^{(1-\epsilon)d}$ for a fixed $\epsilon>0$, up to a factor polynomial in $d$ and $\log(2m)$ and a power of $N$ with exponent $O(d/\log(d+2))$.
The term exponent is therefore sublinear in $d$, for arbitrary admissible partitions.
\end{corollary}

\begin{proof}
Enumerate all subsets $U$ with $\abs{U}\ge\eta'd$; there are at most $2^{d}$ of them.
For each, run the test of \cref{src:11.1:cor3} with $S=\floor{m^{\abs{U}-\eta'd}}$.
For a rational fixed margin one uses the corresponding rounding of the exponent to an integer, which does not change the fixed saving.
For this choice $S\,m^{d-\abs{U}}\le m^{(1-\eta')d}$, so each test costs $\poly(N,d,\log(2m))\,m^{(1-\epsilon)d}$ for a fixed small $\theta$, as in \cref{src:11.1:thm2}.
A subset $U$ as in the promise has $\abs{U}\ge\eta'd$, because a nonzero fiber has support at least one.
So under the promise a nonzero $F$ yields a witness for at least one $U$.

Let $\gamma=\gamma(p,\eta)>0$ be the constant of \cref{src:10.1:cor2}.
For $N>d^{\gamma}$, the factor $2^{d}$ of the enumeration is absorbed into $N^{O(d/\log(d+2))}$.
For small $N\le d^{\gamma}$, invoke the algorithm of \cref{src:10.1:cor2} for few terms, which needs no promise on the support.
\end{proof}

The promise of \cref{src:11.1:cor4} can hold even when the support of $F$ as a whole has constant positive density.
The guarantee is one-sided outside the promise: a returned witness is always a nonzero coefficient of $F$, while the answer that $F=0$ can be wrong.
We make no claim that every sum of few partition products has such a sparse fiber.

\begin{remark}\label{src:11.1:rem2}
The constructions of this subsection were checked by exact computation on small instances.
The computation implements the quotient $k[X]/(X^{n^{2}}-a)$ over the constant base field and the generation of geometric sequences through the rational series \eqref{eq:S16a:geom-series}.
It does not rely on any routine that finds primitive elements.
In small examples in characteristics $2$, $3$, $5$ and $7$ it verifies that $818$ products of conjugates are distinct.
It compares $252$ entries of the sequences of single factors and $48$ entries of the assembled sequences of fibers with independent evaluations of the dense arrays at the geometric points.
It runs $12$ instances with a sparse answer and $12$ instances with a sparse fiber.
These include dense separable terms that cancel across different partitions, and a sparse answer whose geometric value at $j=0$ vanishes.
The arguments for the order of $\beta$ and for the Vandermonde matrix are the symbolic proofs given above.
They are not extrapolated from these finite checks.
\end{remark}

\subsection{A single universal irreducible modulus as advice}
\label{sec:src:11.2}

A sketch is a linear map from the coefficient space $\F_p^{M}$, $M=m^{d}$, to a smaller space $\F_p^{Q}$.
We say that a sketch hits an array $F$ when the image of $F$ is nonzero.
A sketch that hits every nonzero member of a class of arrays reduces zero testing on the class to computing the image.
In \cref{sec:src:11.1} the map $F\mapsto(P_F(\beta^{j}))_{j<S}$ was a sketch of this kind for the arrays with at most $S$ nonzero coefficients.

Here the class is much larger.
It consists of all sums of at most $N$ partition products with scopes of size at most $h$, with no promise of sparsity and no condition on the partitions.
We show that one sketch of a simple form hits every nonzero member of this class.
The sketch reduces the polynomial $P_F$ of \eqref{eq:S16a:univariate} modulo one fixed irreducible polynomial $g$ over $\F_p$.
The degree of $g$ is only a little larger than the number of digits in base $p$ that suffice to write down a member of the class.
When the scopes are large, no linear sketch can have a much smaller output.
Given $g$, the residue of an input can be computed from its factor tables in time close to the size of the largest table.

The polynomial $g$ depends only on the parameters $(p,d,h,m,N)$.
Its existence is proved by counting, and the proof gives no efficient way to find it.
The result is therefore nonuniform: $g$ is a piece of advice that the algorithm must be given.
\Cref{src:11.2:rem1} states what this does and does not give.

\subsubsection{The class and its size}
\label{sec:src:11.2.1}

This part fixes the class and counts its members.

\begin{definition}\label{src:11.2:def1}
Fix a prime $p$, an alphabet size $m\ge 2$, a number $d\ge 1$ of groups, a maximal scope $1\le h\le d$, and a maximal number $N\ge 1$ of products.
Put $M=m^{d}$.
A legal product is a product over a partition of $[d]$ in which every block has size at most $h$.
We write $\mathcal{C}_{N,h}\subseteq\F_p^{M}$ for the set of all sums of at most $N$ legal products, over arbitrary partitions.
\end{definition}

The partitions need not be selected in advance, and they need not be compatible or balanced.
Zero products can pad a sum to exactly $N$ products.
Put $d=qh+r$ with $0\le r<h$, and
\begin{equation}\label{eq:S16a:HD}
  H=qm^{h}+\one_{r>0}\,m^{r},\qquad D=N\bigl(H+\ceil{d\log_p(d+1)}\bigr).
\end{equation}
The proof of the next lemma shows that $H$ is the largest total length that the factor tables of one legal product can have.
The number $D$ counts digits in base $p$ that suffice to write down a member of the class.

\begin{lemma}\label{src:11.2:lem1}
We have $\abs{\mathcal{C}_{N,h}}\le p^{D}$.
\end{lemma}

\begin{proof}
We claim that the sum of the table lengths of any legal product is at most $H$.
A partition with blocks of sizes $s_1,\dots,s_w$ has total table length $\sum_i m^{s_i}$.
Take two blocks that are not full, of sizes $a\le b<h$; in this proof $a$ and $b$ denote sizes of blocks.
If $a+b\le h$, merge them.
This does not decrease the sum of the corresponding powers of $m$, since $m^{a+b}\ge m^{a}+m^{b}$ for positive $a,b$ and $m\ge 2$.
Otherwise move individual units from the smaller block to the larger one until the larger block is full.
Each such move does not decrease the sum of the corresponding powers of $m$, because $m^{b+1}-m^{b}\ge m^{a}-m^{a-1}$ when $a\le b$.
Both operations keep all block sizes at most $h$ and reduce the number of blocks that are not full.
Iteration ends with at most one block that is not full, that is, with $q$ blocks of size $h$ and one block of size $r$ if $r>0$.
This packing has total table length $H$, which proves the claim.

There are at most $d^{d}$ labelled partitions of $[d]$, so the number of legal products is at most $p^{H}d^{d}$.
Raising to the power $N$ for the $N$ terms gives at most $p^{NH}d^{Nd}\le p^{D}$ sums.
\end{proof}

This count is an upper bound on the number of tensors.
It does not claim that the description of a tensor by partitions and tables is unique.

There is also a lower bound on the output dimension of any linear sketch for this class.

\begin{proposition}\label{src:11.2:prop1}
Let a linear map from $\F_p^{M}$ to $\F_p^{Q}$ be nonzero on every nonzero member of $\mathcal{C}_{N,h}$.
Then its output dimension $Q$ is at least
\begin{equation}\label{eq:S16a:sketch-lower}
  m^{h}\min(N,m^{d-h}).
\end{equation}
\end{proposition}

\begin{proof}
Fix a block $B$ of size $h$ and $v=\min(N,m^{d-h})$ distinct tuples of labels on the complementary groups.
Consider the partition that consists of $B$ and of the complementary singletons.
In this partition, a completely arbitrary table on $B$ multiplied by delta factors on the singletons is a legal product whose support lies over one prescribed complementary tuple.
Sums of $v$ such products, one for each of the chosen tuples, span a linear space of dimension $vm^{h}$ that is entirely contained in $\mathcal{C}_{N,h}$.
A linear map that hits every nonzero member of the class must be injective on this space.
Its output dimension is therefore at least $vm^{h}$.
\end{proof}

When $h$ is a fixed positive fraction of $d$ and $N\le m^{d-h}$, the lower bound \eqref{eq:S16a:sketch-lower} nearly matches $D$ in \eqref{eq:S16a:HD}.
The overhead $\ceil{d\log_p(d+1)}$ for the partitions is harmless as the table length grows.
If $N\ge m^{d-h}$, the class contains the entire coefficient space, so no linear sketch can compress it.

\subsubsection{Existence of the modulus}
\label{sec:src:11.2.2}

The next theorem is the main statement of this subsection: one irreducible polynomial suffices for the whole class.

\begin{theorem}\label{src:11.2:thm1}
There exists a monic irreducible $g(t)\in\F_p[t]$ of degree
\begin{equation}\label{eq:S16a:modulus-degree}
  L\le\min\bigl\{M,\ \max\bigl(4,\,D+\ceil{\log_p(4M)}\bigr)\bigr\}
\end{equation}
such that the linear map $F\mapsto P_F\bmod g$, where
\[
  P_F(t)=\sum_{u\in\{0,\dots,m-1\}^{d}}F[u]\,t^{\sum_{i=0}^{d-1}u_im^{i}},
\]
is nonzero on every nonzero $F\in\mathcal{C}_{N,h}$.
The polynomial $g$ depends only on $(p,d,h,m,N)$, not on the input partitions or tables, and has $O(L\log p)$ advice bits.
\end{theorem}

The output $P_F\bmod g$ is a single element of the field $\F_p[t]/(g)\cong\F_{p^{L}}$.
It is not a collection of unrelated probes.
By \cref{src:11.2:prop1}, the degree $L$ of this field over $\F_p$ has the right order, in terms of the size of the parameters, when the scopes are large.

The proof is a count.
A nonzero polynomial $P_F$ has degree less than $M$, so few irreducible polynomials of degree $L$ divide it.
The class has at most $p^{D}$ members, and there are at least $p^{L}/(2L)$ irreducible polynomials of degree $L$.
Once $L$ exceeds $D$ by a little, some irreducible polynomial divides no nonzero $P_F$.

\begin{proof}
All nonzero $P_F$ have degree at most $M-1$.
A nonzero polynomial of that degree has fewer than $M/L$ distinct monic irreducible factors of degree $L$.

For any $L\ge 4$, the number of monic irreducible polynomials over $\F_p$ of degree $L$ is at least $p^{L}/(2L)$.
Indeed, in $\F_{p^{L}}$ the elements of lower degree over $\F_p$ lie in proper subfields, whose union has size at most
\[
  \sum_{j=1}^{\floor{L/2}}p^{j}\le\frac{p^{L}}{2}.
\]
The remaining elements have degree $L$, and they are grouped into orbits of size $L$ under the Frobenius map.
Each orbit is the set of roots of one monic irreducible polynomial of degree $L$.

Suppose first that $L=\max(4,D+\ceil{\log_p(4M)})<M$.
By \cref{src:11.2:lem1} the class has at most $p^{D}$ nonzero members.
The total number of irreducible polynomials of degree $L$ that divide some nonzero $P_F$ with $F$ in the class is therefore at most
\[
  p^{D}\,\frac{M}{L}<\frac{p^{L}}{2L},
\]
where the inequality holds because $p^{L}\ge 4Mp^{D}$.
Choose an irreducible polynomial outside this set.
If the minimum in \eqref{eq:S16a:modulus-degree} is $M$, every monic irreducible polynomial of degree $M$ works, by the bound on the degree of $P_F$.

The map $F\mapsto P_F$ is linear and sends distinct indices to distinct exponents, so no two coefficients of $F$ collide.
Hence $P_F\neq 0$ when $F\neq 0$, and the residue modulo the chosen $g$ is nonzero for every nonzero $F$ in the class.
This proves the assertion.
\end{proof}

Linearity of the sketch has two useful consequences.

\begin{corollary}\label{src:11.2:cor1}
Let $g$ be as in \cref{src:11.2:thm1}.
\begin{enumerate}[label=(\roman*)]
\item Given any list of at most $N$ legal products, the rank of their coefficient vectors equals the rank over $\F_p$ of their residue vectors, each of which has $L$ coefficients.
\item A nonzero residue permits recovery of a nonzero coefficient of $F$, by bisecting the allowed labels on each group and retaining a restriction with a nonzero residue.
Only $O(d\log(2m))$ additional evaluations are needed.
\end{enumerate}
No assumption is made on ordinary ranks across the original partitions.
\end{corollary}

\begin{proof}
For (i), every linear combination of the listed products with scalar coefficients is again a sum of at most $N$ legal products, hence a member of the class.
So the sketch is nonzero on every nonzero element of the span of the list.
It is therefore injective on this span, and an injective linear map preserves rank.

For (ii), divide the allowed labels of one group into two halves, and restrict $F$ to each half by zeroing the excluded entries of the factors that contain the group.
The sum of the two restrictions is the preceding tensor, and each restriction remains in the same class.
So their residues add up to the preceding nonzero residue, and one of them is nonzero.
After all groups have been reduced to one label, the remaining tensor has a single coefficient, which is nonzero.
\end{proof}

\subsubsection{Evaluation given the modulus}
\label{loc:S16a:evaluation}

The existence of $g$ alone would not suffice if obtaining a residue required expanding the full tensor.
The next result bounds the cost of computing residues directly from the factor tables.

\begin{proposition}\label{src:11.2:prop2}
Fix $p$, $C>0$ and $\theta>0$.
For $d\le m^{C}$, given the single advice polynomial of \cref{src:11.2:thm1}, the deterministic bit time for the zero test and for the rank and witness operations of \cref{src:11.2:cor1} is bounded by
\begin{equation}\label{eq:S16a:eval-cost}
  \poly_{p,C,\theta}(N,d,\log(2m))\,(m^{h}+L)^{1+\theta}\,m^{\delta(m)(h+1)},
\end{equation}
where $\delta(m)\to 0$ for fixed $p,C,\theta$, uniformly in $h\le d$ and $N$.
\end{proposition}

In particular, for fixed $d$ and $h$ this is $\poly(N)\,m^{h+\epsilon}$ for any fixed $\epsilon>0$ and sufficiently large $m$, since $\theta$ is freely chosen and $L\le D+O(1+\log M)$.
For $h\le(1-\eta)d$ and $d\le m^{C}$, the bound gives a fixed saving against the exponent $d$ of the dense array.
Its dependence on $N$ is polynomial, so the term exponent is a constant and in particular sublinear in $d$.
The bound \eqref{eq:S16a:eval-cost} covers all the work on a given input once the advice is supplied; it does not include finding the advice.
\Cref{src:10.1:thm1} remains the separate result with advice that does not depend on the degree or on the alphabet, and it covers other regimes.

We use one imported result, the deterministic algorithm for multivariate multipoint evaluation of Bhargava, Ghosh, Kumar and Mohapatra.
We state its bound in notation chosen to avoid clashes with ours.
Here $\log_p^{\circ j}$ is the $j$-fold iterate of $\log_p$, and $\log_p^{*}$ is the iterated logarithm to base $p$.

\begin{theorem}[{\cite[Theorem 7.1]{BGKM21}}]\label{src:11.2:thm2}
Consider polynomials in $n$ variables of individual degree less than $b$ over the field $\F_{p^{a}}$, and $U$ evaluation points.
For every integer $j$ with $0\le j\le\log_p^{*}a$, such a polynomial can be evaluated deterministically at the $U$ points with cost at most
\begin{equation}\label{eq:S16a:bgkm}
  \bigl[U(2bp\log_p(bp))^{j}+(2Rbp\log_p(bp))^{n}\bigr]\,O(j+1)^{n}\,\poly(a,b,n,p),
  \qquad R=\max\bigl(2,\log_p^{\circ j}a\bigr).
\end{equation}
\end{theorem}

We apply this bound as it is stated, with $j=1$.
We do not use any informal assertion that the algorithm is nearly linear uniformly in all parameters.
The reductions by interpolation and by splitting into digits in the proof below, and the argument for the universal modulus above, are proved in this paper.

The idea of the proof of \cref{src:11.2:prop2} is as follows.
The residue of $F$ is assembled from the residues of the factor tables, as in \eqref{eq:S16a:univariate-product}.
The residue of one table on a scope $B$ is the value of a polynomial in $\abs{B}$ variables at a point whose entries are the polynomials $t^{m^{i}}\bmod g$.
We compute this value by evaluation and interpolation.
Before reduction modulo $g$, the composition is a polynomial in $t$ of bounded degree.
We evaluate it at sufficiently many points of an auxiliary field with \cref{src:11.2:thm2}, interpolate, and reduce modulo $g$.
Applied directly, with degree $m$ in each variable, the bound \eqref{eq:S16a:bgkm} would lose a factor polynomial in $m$.
To avoid this we write each label in a base $b=m^{o(1)}$, which gives a polynomial with more variables of small individual degree.

\begin{proof}[Proof of \cref{src:11.2:prop2}]
For each group $i$, compute $G_i=t^{m^{i}}\bmod g$ as a polynomial of length $L$, by repeated squaring.
The residue of a factor table $f_B$ on a scope $B$ equals
\begin{equation}\label{eq:S16a:table-residue}
  \Bigl(\sum_{u_B}f_B[u_B]\prod_{i\in B}G_i(t)^{u_i}\Bigr)\bmod g(t).
\end{equation}
Multiply the factor residues of each product and sum the term residues.
Because the blocks in a product are disjoint, exponents add without ambiguity, and the result is $P_F\bmod g$.
The remaining task is the modular composition \eqref{eq:S16a:table-residue} for a single table.

Splitting into digits avoids a polynomial loss in the alphabet.
Set
\[
  b=\max\bigl(2,\ceil{\exp\sqrt{\ln(2m)}}\bigr),\qquad v=\ceil{\log_b m}.
\]
For each $u_i<m$ take its $v$ digits in base $b$, so that $u_i=\sum_{j<v}u_{i,j}b^{j}$.
The expression \eqref{eq:S16a:table-residue} is the value at $y_i=G_i$ of the dense polynomial $\sum_{u_B}f_B[u_B]\prod_{i\in B}y_i^{u_i}$.
Replace this polynomial by the polynomial $\sum_{u_B}f_B[u_B]\prod_{i\in B}\prod_{j<v}y_{i,j}^{u_{i,j}}$ in $n=\abs{B}v$ variables of individual degree less than $b$.
Its coefficients are placed according to the digits and padded by zeros where the digits do not come from a label below $m$.
Its table size is $b^{\abs{B}v}\le(bm)^{\abs{B}}$.
Each substituted univariate polynomial is now
\[
  G_{i,j}=\bigl(G_i^{\,b^{j}}\bmod g\bigr),
\]
of degree less than $L$.
Compose the digit polynomial with these inputs without reducing the result modulo $g$.
The composition is a polynomial in $t$ of degree at most $n(b-1)(L-1)$.
Its residue modulo $g$ is \eqref{eq:S16a:table-residue}, because $\prod_{j<v}G_{i,j}^{\,u_{i,j}}\equiv G_i^{\,u_i}\pmod g$.

Let $U=n(b-1)(L-1)+1$.
By \cref{src:11.1:lem1}, construct an auxiliary field $K$ of characteristic $p$ with degree $a=O_p((\log(2U))^{2})$ over $\F_p$ and an element $\beta$ of order at least $U$.
Enlarge it by a fixed minimum amount, so that the polynomial arithmetic of \cref{src:11.1:lem3} is available and $\log_p^{*}a\ge 1$.
Take the first $U$ powers of $\beta$; these geometric points are distinct.
In the auxiliary field, compute the values of all $G_{i,j}$ at these points by the method of \cref{src:11.1:lem3}: the values of a polynomial $\sum_e c_et^{e}$ at the points $\beta^{0},\beta^{1},\dots$ are the sums $\sum_e c_e(\beta^{e})^{j}$.

The field $K$ may be supplied to the algorithm of \cref{src:11.2:thm2} in the form of a polynomial basis over $\F_p$.
In the construction of \cref{src:11.1:lem1} the root of the binomial generates the field over the constant base field.
The power of this root that the binomial prescribes is the root of unity chosen in the constant base field.
It generates the constant base field over $\F_p$ when that field is quadratic over $\F_p$, because its order does not divide $p-1$.
Hence the root of the binomial generates the whole field over $\F_p$.
Its minimal polynomial and the change of representation can also be obtained by ordinary linear algebra on the explicit basis of the field, in time polynomial in $a$.
All field arithmetic outside \cref{src:11.2:thm2} costs $\poly_p(a)$ bits per operation.

Invoke \cref{src:11.2:thm2} on the resulting $U$ points in $K^{n}$.
This gives the values of the composition at the $U$ geometric points.
The composition is a polynomial in one variable of degree below $U$, so interpolation recovers it exactly.
For completeness, the arithmetic cost of interpolation at the geometric points can be made $O_\theta(U^{1+\theta})$ operations in the auxiliary field, using polynomial multiplication with a fixed number of blocks as in \cref{src:11.1:lem3}.
Form the product of the $U$ linear factors by a balanced tree.
Evaluate its derivative at the points by the method of \cref{src:11.1:lem3}.
Then form the sum of the simple fractions whose numerators are the values divided by the derivatives.
Its numerator over the common denominator is the Lagrange interpolant.
The remainder modulo the monic polynomial $g$ follows quickly by truncated inversion of the power series of the reversed polynomial.
All this works also in characteristic two, since the derivative of a product with distinct roots is nonzero at each of its roots.
The same operations apply to the computation of the initial reduced powers and to the multiplication of the final residues, after embedding coefficients from the base field into $K$ if necessary.
The answers remain exact and lie over $\F_p$.
All initialization and all remaining operations cost a factor polynomial in $N,d,\log(2m)$ times the nearly linear bounds, in the lengths of the polynomials, that were just stated.

It remains to quantify the dependence on the alphabet.
Since $L\le M$ and $d\le m^{C}$, we have
\[
  \log(2U)=O\bigl(d\log(2m)+\log(2d)\bigr),\qquad R=\max(2,\log_p a)=O_{p,C}(\log(2m)).
\]
Also $n=O\bigl(\abs{B}\sqrt{\log(2m)}\bigr)$, $b=m^{o(1)}$, $\log b=\Theta(\sqrt{\log m})$, and $U\le L\,\poly(d,\log(2m))\,b$.
The second term of \eqref{eq:S16a:bgkm}, after including its constant factor that is exponential in $n$, is
\[
  b^{n}\exp\bigl(O_{p,C}(n\log\log(3m))\bigr)
  \le m^{\abs{B}}\exp\Bigl(O_{p,C}\bigl((\abs{B}+1)\sqrt{\log(2m)}\,\log\log(3m)\bigr)\Bigr).
\]
The first term, with $j=1$, is at most $L\,\poly(d,\log(2m))\,m^{o(\abs{B}+1)}$ by the same estimates.
The polynomial dependence on $a,b,n,p$ costs only factors polynomial in $d$ and $\log(2m)$, and a factor $m^{o(1)}$.
The polynomial multiplications, the geometric evaluations and the interpolation cost at most
\[
  (m^{h}+L)^{1+\theta}\,m^{o(h+1)}\,\poly(d,\log(2m)),
\]
after choosing the internal multiplication exponent no larger than $1+\theta$.

Repeat this for the at most $Nd$ tables, and multiply and add the residues of length $L$.
The rank of a list, when requested, is computed from the $L\times N$ matrix of residues in $O(LN^{2})$ operations in the base field.
The recovery of a witness by restrictions multiplies the cost by $O(d\log(2m))$.
This proves \eqref{eq:S16a:eval-cost}.
One may take $\delta(m)=O_{p,C,\theta}\bigl(\log\log(3m)/\sqrt{\log(2m)}\bigr)$, with enlarged constants for the small values of $m$.
\end{proof}

\begin{remark}\label{src:11.2:rem1}
The evaluation with a single modulus has an exponent approaching the largest exponent of an input table, even for a fixed number of groups.
The construction of a modulus that is guaranteed to be good is still nonuniform.
An exhaustive search over irreducible polynomials and over members of the class would cost a time exponential in the count of table parameters.
The count of bad moduli in the proof of \cref{src:11.2:thm1} does not give a short list of candidates that can be produced deterministically.
In particular, no transfer to a uniform lower bound is asserted.
The result establishes two things: the existence of a succinct universal sketch into one field, of nearly minimal degree and for all scopes, and its fast evaluation.
The problem of constructing such a sketch uniformly is a separate problem, and it is not solved here.
\end{remark}

\begin{remark}\label{src:11.2:rem2}
The statements of this subsection were checked by exact computation in small cases.
For alphabet $m=2$ over $\F_2$, the computation enumerates all partition products in four small cases and forms all sums with the specified number of terms.
It then finds, by exhaustive search, the monic irreducible polynomials of least degree that hit every nonzero member of the class.
For $(d,h,N)=(3,2,1)$, $(3,2,2)$, $(4,2,1)$ and $(4,1,2)$ it finds $81$, $255$, $513$ and $2349$ nonzero tensors and least degrees $5$, $8$, $5$ and $8$, respectively.
In particular the same modulus $t^{5}+t^{2}+1$ of degree five works for all $513$ tensors that are one product on four binary groups with arbitrary scopes of at most two groups, and not only for a single cut.
The computation also compares $120$ independent expansions of mixed-cut coefficient arrays with direct modular composition and with composition after splitting into digits, over $p=2,3,5,101$.
For $p=101$ it independently checks the reduction by interpolation.
It checks the reductions; it does not reimplement the imported algorithm of \cref{src:11.2:thm2} for large instances.
These small computations are exact validations.
They do not indicate how to find an advice modulus efficiently.
\end{remark}

\subsection{Exact contractions for three and four partitions, and activity depth}
\label{sec:src:11.3}

The tests of this subsection use the overlap of the terms.
Write $H_a=\prod_{B\in\pi_a}f_{a,B}$ for the $a$-th term, so that $F=\sum_a H_a$.
The basic computation is a contraction: the sum, over all indices $u$, of a product of a few terms, $\sum_u H_{a_1}(u)\cdots H_{a_q}(u)$.
Computed directly, a contraction costs at least $m^{d}$ operations.
We show that it can be computed with $\poly(d)\,m^{(1-\epsilon)d}$ operations whenever the $q$ partitions involved satisfy a combinatorial condition on triples of groups (\cref{src:11.3:thm2}).
The condition always holds for three partitions with admissible scopes.
For four partitions it holds when every scope has size at most $(3/4-\xi)d$, and it can fail at $3d/4$ (\cref{src:11.3:thm3,src:11.3:ex1}).

Contractions over a suitable ring count the indices at which chosen terms take prescribed nonzero values.
When at most three terms are nonzero at every index, these counts for sets of at most three terms determine the number of nonzero coefficients of $F$.
This gives a uniform zero test with witness for such inputs, and for inputs with at most four nonzero terms at every index under the stronger bound on the scopes (\cref{src:11.3:thm4}).
The answer $F$ may be dense and the partitions are arbitrary.
The promise is a condition on the terms, and it says nothing about the support of $F$.
The subsection ends with a limit.
For general inputs, the joint statistics of every proper subset of the terms do not determine whether $F=0$ (\cref{src:11.3:thm5}).

\subsubsection{Contraction from free triples}
\label{sec:src:11.3.1}

Consider $q\ge 1$ partitions $\pi_1,\dots,\pi_q$ of a common set $[d]$.
Every block has size at most $h\le(1-\eta)d$, with fixed $\eta>0$.
For every block of every partition there is an explicit table over a commutative ring $R$, on an alphabet of size at most $m\ge 2$.
We wish to compute the scalar
\begin{equation}\label{eq:S16a:contraction}
  Z=\sum_{u\in[m]^{d}}\ \prod_{a=1}^{q}\ \prod_{B\in\pi_a}f_{a,B}(u_B).
\end{equation}
We call $Z$ the contraction of the $q$ partition products.

The method is the following.
Suppose that there are three disjoint sets $A_1,A_2,A_3$ of groups such that every block of every partition misses at least one of them.
Fix the labels of all groups outside these sets.
Then every factor depends on the labels of at most two of the three sets, and the sum over the labels of the three sets has the shape $\sum_{i,j,k}(M_{12})_{ij}(M_{23})_{jk}(M_{13})_{ik}$ for three matrices.
A matrix product computes this faster than the direct sum over all triples $(i,j,k)$.
The saving grows with the size of the three sets.
The next definition gives a condition under which sets of size proportional to $d$ exist.

\begin{definition}\label{src:11.3:def1}
Call an ordered triple $(x_1,x_2,x_3)\in[d]^{3}$ free if in every partition its three entries are not all in one block.
Repetitions of entries are allowed.
The density of free triples is the number of free triples divided by $d^{3}$; we denote it by $\gamma$.
\end{definition}

For instance, a triple $(x,x,y)$ is free when $x$ and $y$ lie in different blocks of every partition, and a triple $(x,x,x)$ is never free.
If $d\ge 3$ and a free triple exists, then a free triple with three distinct entries exists.
Indeed, a free triple with a repeated entry already contains two entries that lie in distinct blocks in every partition, and the repeated entry can be replaced by any third group.

The next lemma turns a positive density of free triples into three large disjoint sets of the kind described above.

\begin{lemma}\label{src:11.3:lem1}
If $\gamma>0$, there are pairwise disjoint sets $A_1,A_2,A_3\subseteq[d]$ of equal size
\begin{equation}\label{eq:S16a:chunk-size}
  s\ge\frac{\gamma}{8\cdot 12^{q}}\,d,
\end{equation}
such that every block of each supplied partition is disjoint from at least one entire $A_i$.
The sets can be computed deterministically in polynomial bit time in $d,q$ (for $d\ge 3$), without assuming a simultaneous balanced cut.
\end{lemma}

The proof chooses the sets at random and then removes the randomness.
For each partition we pick two of the three indices, say $i$ and $j$, and give each block of the partition one of two labels.
Groups that go to $A_i$ must lie in blocks with the first label, and groups that go to $A_j$ in blocks with the second label.
This forces every block of that partition to miss $A_i$ or $A_j$.
A free triple $(x_1,x_2,x_3)$ has a chance of at least $12^{-q}$ that $x_1,x_2,x_3$ are admitted to the three sets, and this gives the expected size.

\begin{proof}
For each partition independently, choose one of the three unordered pairs of indices $\{1,2\}$, $\{1,3\}$, $\{2,3\}$ uniformly, and write it as $ij$ with $i<j$.
Give every block of the partition an independent uniform binary label.
A partition that chose the pair $ij$ imposes two requirements: a group eligible for the set with index $i$ must lie in a block labelled zero, and a group eligible for the set with index $j$ must lie in a block labelled one.
The third index has no requirement from this partition.
Let $E_i$ be the set of groups that satisfy all the requirements for the index $i$.
In a partition that chose $ij$, no block meets both $E_i$ and $E_j$.

Fix any ordered free triple $(x_1,x_2,x_3)$.
It lies in $E_1\times E_2\times E_3$ if and only if, in every partition, the chosen pair $ij$ is such that $x_i$ lies in a block labelled zero and $x_j$ in a block labelled one.
In each partition at least one of the three pairs of entries lies in two distinct blocks; in fact at least two pairs do.
The probability that such a pair is the one selected and that its two blocks are assigned the two required labels is at least $\tfrac13\cdot\tfrac14=\tfrac1{12}$.
The choices for different partitions are independent.
Thus the expected number of triples in $E_1\times E_2\times E_3$ is at least $\gamma d^{3}/12^{q}$.
Some realization satisfies this bound.
For it, $\abs{E_1}\abs{E_2}\abs{E_3}\ge\gamma d^{3}/12^{q}$, and since each set has size at most $d$, each has size at least $cd$ for $c=\gamma/12^{q}$.

The construction can be made deterministic and exact by the method of conditional expectations.
Choose all the designated pairs first, and then all the individual block labels, one decision at a time.
At each decision we need the conditional expectation of the number of triples in $E_1\times E_2\times E_3$, given the decisions already made.
For every ordered triple this is a product over the partitions of a conditional probability of success.
In a partition whose pair is not yet chosen, this probability is the number of pairs of entries of the triple that lie in distinct blocks, divided by $12$.
In a partition whose pair $ij$ is chosen, it is zero if the two requirements conflict, that is, if $x_i$ and $x_j$ lie in the same block.
Otherwise it is the product of the probabilities of the two required labels, each of which is $0$, $1$ or $\tfrac12$ depending on the values already fixed.
Sum the products over the $d^{3}$ ordered triples.
This gives the conditional expected count at each decision, with polynomial bit lengths, since the denominators are products of at most $q$ powers of $12$.
At each decision choose an option whose conditional expectation is at least the preceding one.
At termination all choices are fixed, and the conditional expectation is the number of triples in $E_1\times E_2\times E_3$.
So the sets obtained satisfy $\abs{E_1}\abs{E_2}\abs{E_3}\ge\gamma d^{3}/12^{q}$, and this is checked at the end.

The sets $E_i$ need not be disjoint.
When $cd\ge 4$, greedily choose disjoint subsets $A_i\subseteq E_i$, each of size $\floor{cd/4}$.
This is possible because the previous two subsets exclude at most twice that many elements from the next set, which has at least $cd$ elements.
If $cd<4$, this size is too small, and we use the entries of any free triple with distinct entries as three singleton sets.
Such a triple exists for $d\ge 3$ by the observation before the lemma.
These choices have $s\ge cd/8$ in every case.
The property that every block is disjoint from $E_i$ or from $E_j$ survives when we pass to subsets, and for the singleton sets it is the definition of a free triple.
\end{proof}

With the three sets at hand, the contraction reduces to matrix products.

\begin{theorem}\label{src:11.3:thm2}
Assume fixed $q,\eta,\gamma_0>0$ and density of free triples at least $\gamma_0$ for the supplied list of partitions.
Then \eqref{eq:S16a:contraction} can be computed deterministically in
\begin{equation}\label{eq:S16a:contraction-cost}
  \poly(d)\,m^{(1-\epsilon)d}
\end{equation}
ring operations, for a fixed $\epsilon>0$ depending only on $q,\eta,\gamma_0$.
For integer tables with bounded bit lengths, or for tables in a fixed integer algebra of finite rank with fixed integral structure constants and coordinates of bounded bit length, the analogous bit bound holds with polynomial overhead in the entry bit lengths, $d$ and $\log(2m)$.
The cost of reading the input is included.
No field extension or division is needed.
\end{theorem}

\begin{proof}
Assume first that $d\ge 3$.
Obtain the three disjoint sets $A_1,A_2,A_3$ from \cref{src:11.3:lem1}; we call them chunks.
Enumerate the assignments of labels on $W=[d]\setminus(A_1\cup A_2\cup A_3)$.
After one such assignment, each factor depends on at most two chunks, because its scope is disjoint from one of them.
Assign every factor to a pair of chunks that contains the rest of its scope.
A factor that depends on one chunk, or on none, can be assigned arbitrarily to a pair that contains its scope.
Write $n=m^{s}$.
Form three $n\times n$ matrices $M_{12},M_{23},M_{13}$, indexed by the labels of the two chunks concerned, whose entries multiply the assigned tables at the corresponding pair of labels.
The scalar for the fixed assignment on $W$ is then $\sum_{i,j,k}(M_{12})_{ij}(M_{23})_{jk}(M_{13})_{ik}$, that is,
\begin{equation}\label{eq:S16a:three-matrices}
  \sum_{i,k}(M_{12}M_{23})_{ik}\,(M_{13})_{ik}.
\end{equation}

The construction of the three matrices costs $O(qdn^{2})$ operations.
Matrix multiplication over any ring takes $O(n^{\omega})$ operations for $\omega=\log_2 7<3$, by padding to the next power of two and recursively using the seven block products of Strassen \cite{Str69}.
To make this imported arithmetic explicit, write two matrices in blocks as
\[
  X=\begin{pmatrix}a&b\\ c&d\end{pmatrix},\qquad Y=\begin{pmatrix}e&f\\ g&h\end{pmatrix},
\]
where, for this display only, the letters $a,\dots,h$ denote blocks.
The seven products are
\[
  (a+d)(e+h),\quad (c+d)e,\quad a(f-h),\quad d(g-e),\quad (a+b)h,\quad (c-a)(e+f),\quad (b-d)(g+h).
\]
Denoting them $P_1,\dots,P_7$, the blocks of the product $XY$ are
\[
  P_1+P_4-P_5+P_7,\qquad P_3+P_5,\qquad P_2+P_4,\qquad P_1-P_2+P_3+P_6 ,
\]
in the order upper left, upper right, lower left, lower right.
Expanding verifies these identities, and no division occurs.
This gives \eqref{eq:S16a:three-matrices} at cost $O(qdn^{2}+n^{\omega})$.

The outer enumeration has $m^{d-3s}$ assignments, and reading all the supplied factors costs at most $qdm^{h}$.
The total is therefore $O(qd)\,m^{d-(3-\omega)s}+qd\,m^{h}$, and by \eqref{eq:S16a:chunk-size} the bound \eqref{eq:S16a:contraction-cost} holds with, for example,
\[
  \epsilon=\min\Bigl\{\eta,\ \frac{(3-\omega)\gamma_0}{8\cdot 12^{q}},\ \frac12\Bigr\}.
\]
One decreases $\epsilon$ if needed to absorb any fixed overhead.

For $d=2$ admissibility forces all blocks to be singletons, and \eqref{eq:S16a:contraction} factors directly into two sums over one group each, computed in $O(qm)$ operations.
For $d=1$ there is no nonempty admissible partition under the stated fixed positive margin.
Unequal alphabets can be padded by zero in one factor of each term on the corresponding group.

For the bit claim, the products that make an entry of one of the three matrices have at most $qd$ factors, so the bit length of an entry is polynomial in $qd$ and in the supplied bit bound.
For an algebra this uses its fixed structure constants.
At each recursive level of the matrix multiplication, the linear forms increase the magnitudes of the coefficients by only a fixed factor.
The ring multiplications at the leaves multiply two such linear forms, and combining the results increases the magnitudes by at most another fixed factor for each level.
Thus the bit length grows by $O(\log n)$ beyond the two input magnitudes, and not by an amount exponential in the depth of the recursion.
Summing over at most $m^{d}$ assignments then adds $O(d\log m)$ bits.
This gives the promised bit bound.
\end{proof}

\subsubsection{Three and four partitions}
\label{sec:src:11.3.2}

The hypothesis on the density of free triples in \cref{src:11.3:thm2} holds automatically in a useful range.

\begin{theorem}\label{src:11.3:thm3}
For at most three supplied partitions with every block of size at most $(1-\eta)d$, the density of free triples is at least $\eta^{3}/3$.
For four supplied partitions with every block of size at most $(3/4-\xi)d$, fixed $\xi>0$, the density of free triples has a strictly positive lower bound depending only on $\xi$.
Consequently every contraction of three partition products on admissible scopes, and every contraction of four partition products with scopes of size at most $(3/4-\xi)d$, has the uniform exact algorithm of cost \eqref{eq:S16a:contraction-cost}.
\end{theorem}

For three partitions the bound comes from a short argument with three random groups.
For four partitions we look at a sample of $L$ random groups.
We represent each group by the word of its four block labels, one label for each partition.
The four coordinates of a word may have different alphabets.
Two groups lie in different blocks of at least three partitions when their words differ in at least three coordinates.
If no two words of the sample differ in three coordinates, the next lemma shows that most of the sample shares one label, and this is unlikely when no block contains three quarters of the groups.

\begin{lemma}\label{src:11.3:lem2}
Consider any finite collection of words with four coordinates, with multiplicities allowed, such that all four coordinates vary and all pairwise Hamming distances are at most two.
Then the distinct words lie within Hamming distance one of a common center word.
Consequently, for one of the coordinates, at least three quarters of the words carry the label of the center in that coordinate, counting multiplicities.
\end{lemma}

\begin{proof}
If all distances were at most one, variation would occur in at most one coordinate.
Indeed, take two words that differ in a coordinate; they differ only there.
Any word that differs from one of them in another coordinate agrees with it in the first coordinate, and so it would be at distance at least two from the other word of the pair.
Since all four coordinates vary, there are words $x,y$ at distance two.
Rename the coordinates so that $x$ and $y$ differ in positions $1$ and $2$.

A word that changes position $3$ relative to $x$ must also change exactly one of the positions $1,2$, to the value of $y$ there, and must leave position $4$ unchanged.
Otherwise it is at distance greater than two from $x$ or from $y$: such a word differs from both $x$ and $y$ in position $3$, and in each of the positions $1,2$ it differs from at least one of them.
The same holds with positions $3$ and $4$ exchanged.
Because both coordinates $3$ and $4$ vary, there is a word $z_3$ that changes position $3$ and a word $z_4$ that changes position $4$.
Their distance is already two in the positions $3,4$, so their first two labels coincide.
Let $c$ be the word with these first two labels and with the common last two labels of $x,y$.

Every word that changes position $3$ must have the same first two labels as $c$, by comparison with $z_4$, and it keeps position $4$.
So it differs from $c$ only in position $3$.
The analogous conclusion holds for words that change position $4$.
Every remaining word changes neither position, and by comparison with $z_3$ it differs from $c$ in at most one of the first two positions.
This proves that all words lie within distance one of $c$.

For each word, the set of positions in which it differs from the center has at most one element.
By averaging over the four coordinates, one coordinate has the label of the center on at least three quarters of the words, counting multiplicities.
\end{proof}

\begin{proof}[Proof of \cref{src:11.3:thm3}]
We begin with three partitions.
Pad the list by repeating partitions if necessary.
Consider any two of them, and take independent uniform $X,Y,Z$ on $[d]$.
With probability at least $\eta$, the groups $X,Y$ lie in different blocks of the first partition; we say that they differ in it.
If they also differ in the second, there is already a pair that differs in both.
Otherwise $Z$ lies outside their common block of the second partition with probability at least $\eta$.
Since $X,Y$ differ in the first, at least one of the pairs $XZ,YZ$ then differs in both.
Thus the probability that some pair differs in both is at least $\eta^{2}$.
Each of the three pairs is an independent uniform pair, so the union bound over the three pairs shows that an independent uniform pair differs in both with probability at least $\eta^{2}/3$.
Use this for the first two partitions.
Conditional on that event for $X,Y$, either they already differ in the third partition, or an independent $Z$ lies outside their common block of the third partition with probability at least $\eta$.
In both cases $(X,Y,Z)$ is free.
Hence the density of free triples is at least $\eta^{3}/3$.

Now consider four partitions.
Put $\rho=3/4-\xi$ and sample $L$ independent uniform groups, where $L$ is a sufficiently large constant depending only on $\xi$.
Fix one position of the sample and one partition.
Conditional on the block of the group at that position, the number of the other $L-1$ sampled groups in that block is binomial with success probability at most $\rho$.
The probability that this block contains at least $3L/4$ of the sample is at most $\exp(-\xi^{2}(L-1)/2)$, when $L$ is large enough that $(3L/4-1)/(L-1)\ge\rho+\xi/2$.
This elementary tail bound for Bernoulli variables follows from the exponential moment bound
\[
  \mathbb{E}\,e^{t(X-\mathbb{E}X)}\le e^{t^{2}/8}
\]
for a Bernoulli variable $X$, followed by Markov's inequality and optimization over $t$.
The moment bound holds because the second derivative of the logarithm of the moment generating function is again the variance of a Bernoulli variable, which is at most $1/4$.
Taking the union over the four partitions and the $L$ possible positions, the probability that some block contains at least three quarters of the sample is at most
\[
  4L\exp\bigl(-\xi^{2}(L-1)/2\bigr)\le\frac12
\]
for sufficiently large fixed $L$.
On the complementary event the sampled block labels vary in every coordinate, and no label occurs on three quarters of the sample.
By \cref{src:11.3:lem2} there must then be a pair of positions whose groups differ in at least three of the four partitions.
By the union bound over the $\binom L2$ pairs of positions, an independent uniform pair of the original groups differs in at least three partitions with probability at least $1/(2\binom L2)$.
Given such a pair, an independent third group lies outside their common block of the remaining partition with probability at least $1-\rho$, and then the triple is free.
If the pair already differs in every partition, the triple is free with probability one.
The density of free triples is therefore at least
\[
  \frac{1-\rho}{2\binom L2}>0 .
\]

The last assertion of the theorem follows from \cref{src:11.3:thm2}.
\end{proof}

The bound $3/4$ on the scopes is sharp for this method.

\begin{example}\label{src:11.3:ex1}
Let $d$ be divisible by four, let $B_1,\dots,B_4$ be disjoint equal quarters of $[d]$, and take the four partitions $\{B_i,[d]\setminus B_i\}$.
Every ordered triple misses some quarter and hence is contained in the complement block of that partition.
There is no free triple, and there are no three nonempty sets that satisfy the conclusion of \cref{src:11.3:lem1}.
The maximum scope is $3d/4$.
If the tables on the complement blocks are arbitrary Boolean tables with three indices, one for each quarter in the block, and the factors on the quarters are one, then the scalar contraction is the number of tetrahedra in a four-partite three-uniform hypergraph with parts of size $m^{d/4}$.
\end{example}

Thus the simple argument with three matrices cannot extend to the threshold $3d/4$ itself.
We do not claim any computational lower bound for the contraction of four arbitrary partition products.

\begin{remark}\label{src:11.3:rem1}
For a general fixed $q$ one also has $\gamma\ge 1-q(h/d)^{2}$.
Indeed, in each partition the probability that a uniform triple lies in one block is $\sum_B(\abs{B}/d)^{3}\le(h/d)^{2}$, and the union bound over the $q$ partitions gives the claim.
So \cref{src:11.3:thm2} also covers other lists of several partitions, whenever this right-hand side is positive.
\end{remark}

The contraction algorithm has a consequence for coefficient arithmetic that does not depend on the rest of this subsection.

\begin{corollary}\label{src:11.3:cor1}
Let $F$ be a sum of $N$ explicit partition products on admissible scopes, over the integers with entries of bounded bit size or over any fixed integer algebra of finite rank.
Then one can compute $\sum_u F(u)^{j}$ for $j\le 3$, and also for $j=4$ if $h\le(3/4-\xi)d$, in bit time
\[
  \poly(N,d,\log(2m),\text{entry bits})\,m^{(1-\epsilon)d}.
\]
Repetition of partitions or of terms is permitted.
\end{corollary}

\begin{proof}
Expand the $j$-th power into at most $N^{j}$ scalar contractions,
\[
  \sum_u F(u)^{j}=\sum_{a_1,\dots,a_j}\ \sum_u H_{a_1}(u)\cdots H_{a_j}(u),
\]
and apply \cref{src:11.3:thm3,src:11.3:thm2} to each of them.
\end{proof}

This computes the third and fourth moments of the coefficients exactly, without constructing the coefficient tensor.
Over $\F_p$, low moments alone do not give a zero certificate for unrestricted inputs.
The next two parts give the positive and the negative statement that hold instead.

\subsubsection{Zero testing with bounded activity}
\label{sec:src:11.3.3}

Let now $F=\sum_{a=1}^{N}H_a$ with $H_a=\prod_{B\in\pi_a}f_{a,B}$, over the fixed prime field $\F_p$.
There is no restriction on the number of different partitions or on the way they overlap.
The promise of this part concerns the number of terms that are nonzero at one index.

\begin{definition}\label{src:11.3:def2}
A term $H_a$ is active at an index $u$ if its value $H_a(u)$ is nonzero.
The activity at $u$ is the number of terms that are active at $u$, and the activity depth of the input is the largest activity over all indices.
We say that the input has simultaneous activity at most $r$ when there are at most $r$ active terms at any index.
\end{definition}

This is a property of the supplied term tables.
It is not a property of the support of $F$ itself: several terms can be active at an index where their sum $F(u)$ vanishes.

The next theorem is a uniform zero test with witness under a bound on the activity.

\begin{theorem}\label{src:11.3:thm4}
Fix $p$ and a scope margin $\eta>0$.
\begin{enumerate}[label=(\roman*)]
\item With simultaneous activity at most three, there is a deterministic zero test, returning a nonzero original coefficient as witness, of cost
\begin{equation}\label{eq:S16a:activity-cost}
  (N+2)^{O(1)}\,\poly(d,\log(2m))\,m^{(1-\epsilon)d}
\end{equation}
for a fixed $\epsilon>0$ depending only on $p,\eta$.
\item If $h\le(3/4-\xi)d$ for a fixed $\xi>0$, the same conclusion holds under simultaneous activity at most four.
\item More generally, for a fixed $r$ the conclusion holds whenever every list of up to $r$ of the supplied partitions has density of free triples at least a fixed $\gamma_0>0$, with the conventions of \cref{src:11.3:thm2} for singleton blocks and for $d=2$.
\item For activity at most two, the promise can itself be verified in the time \eqref{eq:S16a:activity-cost} on arbitrary admissible scopes.
For activity at most three, it can be verified in this time whenever $h\le(3/4-\xi)d$.
\end{enumerate}
\end{theorem}

Outside the ranges of part (iv) there is still a sufficient condition for the promise that can be checked efficiently.
It is described in \cref{src:11.3:rem2}.
We do not assert a test that is correct for every input without a promise.
The term exponent in each part of the theorem is a fixed constant, hence $o(d)$, and the algorithm handles dense nonzero answers directly.

The proof computes the number of nonzero coefficients of $F$ as an integer.
For a set $S$ of at most $r$ terms, a joint histogram gives, for every tuple of nonzero values, the number of indices at which the terms of $S$ take these values.
Each histogram is a single contraction over a group algebra.
An identity of inclusion and exclusion then expresses the indicator of $F(u)\neq 0$ through the values of the terms in subsets $S$, and all subsets with more than $r$ elements drop out when at most $r$ terms are active.
We state the two steps as lemmas.

\begin{lemma}\label{src:11.3:lem3}
Let $S\subseteq[N]$ be a nonempty set of term indices of size $k$, and for $\mathbf{c}\in(\F_p^{\times})^{S}$ define
\begin{equation}\label{eq:S16a:histogram}
  C_S(\mathbf{c})=\abs{\{u : H_a(u)=c_a\text{ for all }a\in S\}} .
\end{equation}
Let $R_S=\Z[(\F_p^{\times})^{S}]$ be the integer group algebra.
For a table entry of a term $a\in S$, put zero in this algebra if its value is zero, and otherwise put the basis element with that value in component $a$ and $1$ in every other component.
Then the scalar contraction \eqref{eq:S16a:contraction} of the $k$ transformed partition products in $R_S$ has the numbers \eqref{eq:S16a:histogram} as its coefficient vector.
\end{lemma}

\begin{proof}
The basis elements of $R_S$ are indexed by the tuples in $(\F_p^{\times})^{S}$, and they multiply componentwise.
The rank of $R_S$ is $(p-1)^{k}$, a constant for fixed $p$ and $r$.
Fix an index $u$ and a term $a\in S$.
The product of the transformed factors of this term at $u$ is zero if some factor is zero, that is, if $H_a(u)=0$.
Otherwise it is the basis element with the value $H_a(u)$ in component $a$ and $1$ elsewhere.
So at an index the product of all transformed factors is zero if any selected term is zero, and otherwise it is the basis element indexed by the tuple of the values $H_a(u)$, $a\in S$.
Summing over all $u$ gives the element of $R_S$ whose coefficient at $\mathbf{c}$ is $C_S(\mathbf{c})$.
\end{proof}

This avoids enumerating one possible nonzero value for every local factor, which could cost a time exponential in $d$.
The whole histogram is computed in the desired time by \cref{src:11.3:thm2}, with the density of free triples supplied by \cref{src:11.3:thm3} or by assumption.
The entries of the histogram are integers and not residues modulo $p$, and no positivity is assumed for the original values in the finite field.

\begin{lemma}\label{src:11.3:lem4}
Let $f(x)=\one_{x\neq 0}$ on $\F_p$, with its values viewed as ordinary integers.
For any nonempty $S$ and $\mathbf{x}=(x_a)_{a\in S}\in\F_p^{S}$ put
\begin{equation}\label{eq:S16a:psi}
  \Psi_S(\mathbf{x})=\sum_{I\subseteq S}(-1)^{\abs{S}-\abs{I}}\,f\Bigl(\sum_{a\in I}x_a\Bigr).
\end{equation}
\begin{enumerate}[label=(\roman*)]
\item If some $x_a=0$, then $\Psi_S(\mathbf{x})=0$.
\item For every vector $\mathbf{x}\in\F_p^{N}$ of term values,
\begin{equation}\label{eq:S16a:lattice-inversion}
  f\Bigl(\sum_{a=1}^{N}x_a\Bigr)=\sum_{\varnothing\neq S\subseteq[N]}\Psi_S(\mathbf{x}|_S).
\end{equation}
\item If at most $r$ terms are active at every index, then
\begin{equation}\label{eq:S16a:support-count}
  \abs{\supp F}=\sum_{1\le\abs{S}\le r}\ \sum_{\mathbf{c}\in(\F_p^{\times})^{S}}\Psi_S(\mathbf{c})\,C_S(\mathbf{c}).
\end{equation}
\end{enumerate}
\end{lemma}

\begin{proof}
For (i), suppose $x_a=0$ and pair each subset $I\subseteq S$ that does not contain $a$ with $I\cup\{a\}$.
The two subsets give the same value of $f$ and opposite signs, so $\Psi_S(\mathbf{x})=0$.

For (ii), expand the right-hand side of \eqref{eq:S16a:lattice-inversion} by \eqref{eq:S16a:psi}.
The coefficient of the summand $f(\sum_{a\in I}x_a)$ for a fixed $I$ is
\[
  \sum_{S\supseteq I}(-1)^{\abs{S}-\abs{I}},
\]
which is zero except when $I$ is the full set $[N]$.
The summand for the empty set is itself zero, because $f(0)=0$.
This is inversion over the Boolean lattice of subsets.

For (iii), fix an index $u$ and apply (ii) to the values $x_a=H_a(u)$.
When at most $r$ of these values are nonzero, part (i) shows that every set $S$ with more than $r$ elements contributes zero, and that among the remaining sets only those on which all values are nonzero contribute.
So the sum on the right of \eqref{eq:S16a:lattice-inversion} truncates at $\abs{S}\le r$ without any error.
Summing this identity over all indices $u$ and using \eqref{eq:S16a:histogram} yields \eqref{eq:S16a:support-count}.
\end{proof}

The equality \eqref{eq:S16a:support-count} is an equality of integers, taken after the additions in the finite field inside $f$.
It is not a count of coefficients modulo $p$.

\begin{proof}[Proof of \cref{src:11.3:thm4}]
Let $r=3$ in part (i), $r=4$ in part (ii), and let $r$ be the given bound in part (iii).
For every set $S$ of at most $r$ term indices, the list of partitions $(\pi_a)_{a\in S}$ has density of free triples bounded below by a positive constant: by \cref{src:11.3:thm3} in parts (i) and (ii), and by assumption in part (iii).
By \cref{src:11.3:lem3} the histogram $C_S$ is one contraction over $R_S$, and \cref{src:11.3:thm2} computes it within its bit bound, since $R_S$ is a fixed integer algebra of rank $(p-1)^{\abs{S}}$ and the transformed entries are zero or basis elements.
There are $O((N+2)^{r})$ sets $S$.

Now evaluate \eqref{eq:S16a:support-count}.
The inner weights $\Psi_S(\mathbf{c})$ are constants that can be computed in advance, and they have absolute value at most $2^{r}$.
Accumulating the histograms of the $O((N+2)^{r})$ subsets requires only $O(d\log m+r\log(N+2))$ bits for each accumulated coefficient.
Under the promise, \cref{src:11.3:lem4} shows that the result is the number $\abs{\supp F}$.
It is nonnegative, and it is zero if and only if $F=0$.

For a witness when the count is positive, bisect the set of allowed labels of a group.
For each half, multiply the factor of each term that contains the group by the indicator of the allowed set, and compute the count of the restricted input.
The two counts add up to the preceding positive count; repeat on a restriction with a positive count.
These restrictions preserve the partitions and the admissibility, and they do not increase the activity depth.
At most $O(d\log(2m))$ extra runs isolate a nonzero coefficient of $F$.
The total cost is the number $O((N+2)^{r})$ of sets, times the bound of \cref{src:11.3:thm2} for one histogram, times $O(d\log(2m))$ for the runs.
For $d=2$ all blocks are singletons and the contractions factor directly, as in the proof of \cref{src:11.3:thm2}.
This proves \eqref{eq:S16a:activity-cost} in parts (i) to (iii).

It remains to verify the promise in part (iv).
Activity depth at most $r$ holds if and only if, for every set of $r+1$ terms, the joint histogram \eqref{eq:S16a:histogram} of their nonzero values has total zero.
If $N\le r$ it holds automatically.
Taking $r=2$ uses only contractions of three partition products and \cref{src:11.3:thm3}, so there is a deterministic verifier for the promise of depth two on all admissible scopes.
Taking $r=3$ uses contractions of four partition products with $h\le(3/4-\xi)d$, which gives a verifier under that bound.
In the general version with a promise on the density, require the same condition on free triples for the lists of $r+1$ partitions to get a verifier.
The density of a list can be computed directly by enumeration of the $d^{3}$ triples.
\end{proof}

\begin{remark}\label{src:11.3:rem2}
There is a different sufficient verifier, valid for all admissible scopes and any fixed $r$.
Form the graph on the terms that has an edge between two terms when their supports intersect; this is decided by the histograms of pairs.
Check that the graph has no clique of size $r+1$.
Every set of terms that are active at one index forms a clique, so the check suffices.
The check need not be necessary, because the edges of a clique in this graph may come from many different indices.
On a failed check of the promise, no conclusion that $F=0$ should be drawn from \eqref{eq:S16a:support-count}.
\end{remark}

The theorem is not a consequence of the tests for sparse answers in \cref{sec:src:11.1}, as the following example shows.

\begin{example}\label{src:11.3:ex2}
In characteristic two, use any $N\ge 3$ admissible partitions, which may cross in any way.
Choose a group, and take $m\ge\binom N3$.
Assign to each label of this group a set of three terms, so that every set of three terms is assigned to some label.
Surplus labels repeat some of the sets.
In each term, set the factor that contains the chosen group to the table that depends only on the label of this group, with value one when the term belongs to the set of the label and zero otherwise.
Set the other factors to one.
Then every index has exactly three active terms, and $F$ is the tensor with all entries one.
Every nonzero fiber of $F$ is completely dense.
The partitions can even be the Walsh bipartitions of \cref{sec:src:10.4}, which have no common fractional margin.
The graph of \cref{src:11.3:rem2} is complete in this example, so that sufficient check alone would not establish the promise.
The verifier of part (iv) of \cref{src:11.3:thm4} does establish it when the bound on the scopes permits.
The input tables in \cref{src:11.3:thm4} need not depend on a single group, and they need not be constant on their supports.
The example only separates the promises.
\end{example}

\begin{remark}\label{src:11.3:rem3}
The first three parts of this subsection were checked by exact computation on small instances.
The computation goes through all sets of binary words with four coordinates in which all four coordinates vary and all distances are at most two.
There are $32$ such sets.
It checks $380$ random lists of four partitions whose blocks are strictly smaller than $3d/4$.
It implements the construction by conditional expectations in the proof of \cref{src:11.3:lem1} and checks the disjoint sets that result.
It implements the group algebra of tuples together with the recursive matrix multiplication by seven products.
It compares $241$ joint contractions, with $147$ nonzero entries of histograms, with histograms computed from the dense arrays.
It checks $15$ counts obtained from the overlaps of the terms against dense sums over the finite field.
These checks are in characteristics $2$, $3$ and $5$, and they include lists of different partitions, pairs of terms that cancel, and activity depth four.
They do not assume positivity or any identity between statistics.
\end{remark}

\subsubsection{Statistics of proper subsets of the terms}
\label{sec:src:11.3.4}

The inversion \eqref{eq:S16a:support-count} decides whether $F=0$ from the statistics of small sets of terms, provided that the activity is bounded.
Without a bound on the activity this fails, even when the joint statistics of all proper subsets of the terms are available.
Over the integers the situation is different.
There the sum of squares $\sum_u F(u)^{2}$, which is a sum of contractions of pairs of terms, vanishes only when $F=0$, and the tests of \cref{sec:src:5} rest on this.
That argument uses positivity, which is not available over $\F_p$ (\cref{sec:src:7.1}).
This part shows that for general inputs no statistics of proper subsets of the terms can take its place.
The statements also allow the statistics to be conditioned on the labels of some of the groups.

\begin{definition}\label{src:11.3:def3}
Let $H=(H_1,\dots,H_N)$ be a supplied ordered list of terms, let $S$ be a subset of the term indices and let $P$ be a subset of the groups.
The $(S,P)$-histogram is the joint distribution of $(H_a(u))_{a\in S}$ and $(u_i)_{i\in P}$ as $u$ ranges over the full grid.
It gives, for every tuple of values in $\F_p^{S}$ and every tuple of labels on $P$, the number of indices $u$ that produce them.
We call the groups in $P$ pinned.
\end{definition}

Every weighted contraction that depends only on these two tuples is determined by this histogram, even if its value function is nonlinear and its target ring is arbitrary.
In particular, the histograms determine any collection of exact scalar contractions of arbitrary functions of the values of at most $\abs{S}$ whole terms, multiplied by functions of the labels of the pinned groups.

We start with two explicit examples.
The first uses scopes of size two and no pinned groups.

\begin{example}\label{src:11.3:ex3}
Take $m=p$ and $N=d\ge 3$, view each label as an element of $\F_p$, and set $H_i(u)=u_i-u_{i+1}$, with the indices of the groups read cyclically.
Each $H_i$ is a legal product: a single factor on two groups, times factors equal to one on the other groups as singletons.
The sum of the terms is zero.
In a second instance replace $H_N$ by $H_N+1$, so that the sum is the constant one.
For every proper subset $S$ of the term indices, the selected rows of the cyclic difference matrix are independent.
Indeed, a linear relation among all the rows has all its coefficients equal, as one sees by looking at each column, so a relation supported on a proper subset is zero.
Hence the selected outputs $(H_a(u))_{a\in S}$ are uniform, each value being taken $p^{d-\abs{S}}$ times, in both instances.
\end{example}

Thus even the entire collection of all statistics of $N-1$ terms, without pinned groups, cannot distinguish zero from nonzero.
This holds on scopes of size two and for every prime.
There is no restriction to statistics that are counts, or to polynomial functions of the selected values.

The second example allows pinned groups.

\begin{example}\label{src:11.3:ex4}
Take $d=p^{k}$ and $N=k+1$, and label the groups by all column vectors of $\F_p^{k}$, including zero.
Use these columns as the generator matrix of the first $k$ rows, and append as last row the negative of the sum of these rows.
The terms are the linear forms in $u\in\F_p^{d}$ given by the rows.
Their sum is zero, and in a second instance the constant one is added to the last term.
Every nonconstant coefficient vector in $\F_p^{N}$ gives a nonzero linear form on the column labels, so the corresponding combination of the rows has a support of size $(1-1/p)d$.
The support of each row itself has that size.
Whenever $\abs{P}<(1-1/p)d$, deleting the columns in $P$ leaves the selected rows of any proper subset independent, since no nonconstant combination can have its entire support in $P$.
It follows that the joint histogram of those term values together with the pinned groups is uniform, both in the zero instance and in the instance shifted to the constant one.
In particular, for $p=2$ the scopes are half of the groups.
\end{example}

The following existence theorem extends this to every fixed admissible fraction of the groups as scope, and to a number of terms linear in $d$.

\begin{theorem}\label{src:11.3:thm5}
Fix $p$ and $0<\rho<1$.
There are constants $\alpha,\tau>0$ depending only on them such that for every sufficiently large $d$ there are an even $N\ge\alpha d$ and two mixed-cut inputs over $\F_p$ on $d$ groups with alphabet $m=p$, each consisting of $N$ legal products on scopes of size at most $\rho d$, with the following properties.
The first sum is zero and the second sum is identically one.
Nevertheless their complete $(S,P)$-histograms agree for every proper subset $S\subsetneq[N]$ and every $P$ with $\abs{P}<\tau d$.
In particular, even adaptive queries to this entire statistical interface cannot distinguish them.
\end{theorem}

This theorem states that the indicated interface does not carry enough information.
It is not a lower bound on the complexity of MCZ.
An algorithm that inspects or changes the explicit factor tables, or that weights over too many groups, escapes its hypothesis.

Both inputs of the proof consist of linear forms $H_i(u)=(Au)_i$ for an $N\times d$ matrix $A$ over $\F_p$ whose rows sum to zero, and the second input adds the constant one to the last term.
For a proper subset $S$ of the rows and a small set $P$ of pinned groups, the histogram is uniform as soon as the rows in $S$ stay independent after the columns in $P$ are deleted.
This holds when every combination of the rows with a nonconstant coefficient vector has many nonzero entries.
We therefore need a matrix with zero column sums, with sparse rows so that the scopes are small, and with large weight for every nonconstant combination of rows.
A random matrix of a suitable kind has these properties.
In the proof the letter $\beta$ denotes a constant and not the field element of \cref{sec:src:11.1}, and $\operatorname{wt}$ denotes the number of nonzero entries of a vector.

\begin{proof}
Choose a constant $0<\beta\le\min(\rho/4,(p-1)/(2p))$, rational if desired.
Take $N$ even, growing linearly with $d$ but with $N\ln p\le\beta d/32$.
For example, take twice the floor of $\beta d/(128\ln p)$, for sufficiently large $d$.
Construct an $N\times d$ random matrix $A$ over $\F_p$ by independent columns as follows.
In a column, choose a uniformly random perfect matching of the $N$ row indices.
For each pair of the matching choose independently a scalar $t$, equal to zero with probability $1-\beta$ and to each nonzero value with probability $\beta/(p-1)$, and assign $t$ and $-t$ to the two matched rows, in either fixed orientation.
Every column sums to zero, including in characteristic two.
The entries of every row are nonzero with probability $\beta$, independently across columns.

Fix any vector $a\in\F_p^{N}$ which is not constant.
One nonempty value class of $a$ has at most $N/2$ entries; choose one index of that class.
In one column, its uniformly chosen matching partner is outside the class with probability at least $1/2$.
Condition on such a matching and on all the random scalars of the column except the scalar of that pair.
The coefficient of this scalar in the entry of $a^{T}A$ for this column is then nonzero, since the two matched entries of $a$ differ.
The largest possible atom of the scalar is $1-\beta$, hence the probability that the entry of $a^{T}A$ is nonzero is at least $\beta$.
Unconditionally, each entry of $a^{T}A$ is nonzero with probability at least $\beta/2$, independently across columns.
Therefore
\begin{equation}\label{eq:S16a:tails}
  \Pr\bigl[\operatorname{wt}(a^{T}A)<\beta d/4\bigr]\le e^{-\beta d/16},\qquad
  \Pr\bigl[\operatorname{wt}(A_{i,*})>2\beta d\bigr]\le e^{-\beta d/3}.
\end{equation}

For completeness, these usual binomial tails follow directly by applying Markov's inequality to the moment generating function of a product,
\[
  \mathbb{E}\,e^{tX}=(1-q+qe^{t})^{d}\le\exp\bigl(dq(e^{t}-1)\bigr),
\]
for a sum $X$ of $d$ independent Bernoulli variables with parameter $q$.
For the lower tail at half the mean take $t=-\ln 2$; this gives an exponent of at most $-dq(1-\ln 2)/2\le -dq/8$, and one uses stochastic monotonicity in $q\ge\beta/2$.
For the upper tail at twice the mean take $t=\ln 2$; this gives the exponent $-(2\ln 2-1)\beta d\le-\beta d/3$.
Both bounds apply even when the stated thresholds are not integers.

Take the union over at most $p^{N}$ nonconstant coefficient vectors and over the $N$ rows.
The failure probability is at most
\[
  e^{-\beta d/32}+Ne^{-\beta d/3}<1
\]
for sufficiently large $d$, because $p^{N}e^{-\beta d/16}\le e^{-\beta d/32}$ by the choice of $N$.
Fix any successful $A$.
All its row supports have size at most $2\beta d\le\rho d$, and every nonconstant combination of its rows has weight at least $\tau d$, where $\tau=\beta/4$.
The only relations among the rows are the constant coefficient vectors, since the column sums are zero.

Take the terms $H_i(u)=(Au)_i$ with $u\in\F_p^{d}$.
Each is represented by one table on the support of its row, namely the table of the corresponding linear form, and by singleton factors equal to one elsewhere.
The support of a row is nonempty because its coefficient vector is nonconstant.
In the second instance add the constant $1$ to the table of the last row.
For sufficiently large $d$ both lists satisfy the scope bound, also on the singleton factors.
Their sums are zero and the constant one, respectively.

Let $S$ be any proper subset of the rows.
Every nonzero combination of the selected rows extends by zeros to a nonconstant coefficient vector, hence has support of size at least $\tau d$.
After restriction to the columns outside any $P$ of size less than $\tau d$, the matrix of the selected rows therefore still has full row rank.
Given any fixed values on $P$, the remaining groups map onto all tuples of term values in $\F_p^{S}$, with fibers of equal size $p^{d-\abs{P}-\abs{S}}$.
The translation by the constant of the last row cannot change these counts.
This proves the equality of the full joint histograms, with the explicit constants above and with an $\alpha>0$ obtained from the allowed linear growth of $N$.
\end{proof}

\begin{remark}\label{src:11.3:rem4}
\Cref{src:11.3:thm5} rules out an unrestricted replacement of positivity by statistics of proper subsets of the terms, however many terms the subsets contain and however accurately the scalar contractions themselves are computed.
It does not contradict the earlier algorithms for inputs with small scopes in \cref{sec:src:8,sec:src:10}, nor the algorithm of \cref{src:11.3:thm4} for bounded activity: the inputs constructed here do not have bounded activity.
For \cref{src:11.3:thm4}, correctness comes from the fact that all the contributions $\Psi_S$ with $\abs{S}>r$ in \cref{src:11.3:lem4} vanish, and not from a heuristic approximation to them.
The theorem also does not rule out adaptive weighting on a sufficiently large set of groups, nor the universal modulus of \cref{src:11.2:thm1}.
\end{remark}

\begin{remark}\label{src:11.3:rem5}
The statements of this part were checked by exact computation on small instances.
The computation enumerates $70$ equalities of joint histograms in \cref{src:11.3:ex3,src:11.3:ex4}, including histograms with pinned groups.
It tests random matrices built from matchings as in the proof of \cref{src:11.3:thm5}, in characteristics $2$, $3$ and $5$.
For these it goes through $12{,}012$ nonconstant combinations of rows, taken modulo the relation given by the vector of all ones, and it verifies the ranks of $360$ selections of rows after random deletions of columns.
All the tested matrices satisfy the required lower bound on the weights of the nonconstant combinations of rows, as a positive fraction of $d$, and the bound on the supports of the rows.
The proof of existence and of the simultaneous equality of histograms in \cref{src:11.3:thm5} is the symbolic argument with probabilities and ranks given above, and not these tests.
\end{remark}

\subsection{Residue and quotient circuits for a composite modulus}
\label{sec:src:11.4}\label{sec:src:11.4.1}

The zero test of \cref{src:11.3:thm4} works over a prime field, under the promise that at every index at most $r$ of the $N$ terms are nonzero.
In this subsection the factor tables hold integers and the modulus is an arbitrary integer $b\ge 2$.
Under the same kind of promise, now read modulo $b$, we obtain more than a zero test.
We build one circuit for the array $R$ of canonical residues of $F$ modulo $b$ and one circuit for the array $Q$ of quotients, so that $F=bQ+R$ at every index.
The circuit for $R$ gives the zero test modulo $b$ together with a witness.
When $R=0$ the circuit for $Q$ computes the quotient $F/b$; \cref{src:8.1,src:9.4} produce such a quotient circuit in other regimes, and \cref{src:7.4} produces both circuits when the modular overlap is bounded.

Two features are new compared with \cref{sec:src:11.3}.
Firstly, when $b$ is composite a product of nonzero residues can be zero, so the nonzero residues do not form a group and the group algebra used there is not available.
Secondly, a table entry may be given by a scalar circuit whose value is far too large to write down, so the construction can only handle residues and circuits for quotients, never the expanded integers.
The promise must also be read with care.
It bounds the number of terms that are nonzero modulo $b$ at an index, and it says nothing about the number of terms that are nonzero as integers.

Throughout this part of the section we call a cost subdense when it is at most a polynomial in the remaining parameters times $m^{(1-\epsilon)d}$ for a fixed $\epsilon>0$.
Such a cost is smaller by a fixed power than the number $m^d$ of entries of the array.

Let $d\ge 2$ and $m\ge 2$, let $b\ge 2$ be an integer modulus, not necessarily prime, and let
\[
F=\sum_{a=1}^{N}P_a,\qquad P_a[u]=\prod_{B\in\pi_a}f_{a,B}[u_B],
\]
be explicit partition products on $d$ groups of alphabet size at most $m$.
Here $\pi_a$ is a partition of the set $[d]$ of groups, $u$ runs over the index tuples, $u_B$ is the part of $u$ on the groups of the block $B$, and $f_{a,B}$ is a table with one entry for each $u_B$.
As in \cref{src:10.1} we call the blocks scopes.
The entries of the factor tables are arbitrary signed integers.
An entry is either written out or given by a scalar integer circuit without division; these scalar circuits may share gates, and we call them scalar DAGs.
Let $L$ denote the binary encoding length of the input, including the pointers into the tables and the scalar DAGs.
We fix $\eta>0$ and assume $\abs{B}\le(1-\eta)d$ for all input scopes.

The promise is stated through the modular activity at an index $u$, which we define as
\[
a(u)=\abs{\{a:\ P_a[u]\not\equiv 0 \pmod b\}}.
\]
It is the number of terms whose value at $u$ is nonzero modulo $b$.
A term whose value at $u$ is a nonzero integer divisible by $b$ does not count.
The maximum of $a(u)$ over all indices is the modular overlap of \cref{sec:src:7.3}.

The outputs are circuits in formal variables.
We take one variable $x_{i,j}$ for each group $i$ and each label $j$ of that group, and for a tuple $u_B$ of labels on a set $B$ of groups we write $x_{u_B}=\prod_{i\in B}x_{i,u_i}$.
An integer array $c$ on the groups of $B$ is encoded by the polynomial $\sum_{u_B}c[u_B]\,x_{u_B}$.
We call such a polynomial typed, with type $B$.
A circuit for the array is a division-free circuit for this polynomial in which every gate computes a typed polynomial, additions combine equal types, and multiplications join disjoint types.
This is the syntactically set-multilinear format of \cref{sec:src:5.1}.
The product of two typed polynomials of disjoint types $B$ and $B'$ encodes the array on $B\cup B'$ whose entry at $(u_B,u_{B'})$ is the product of the two entries, because each monomial $x_{u_B}x_{u_{B'}}$ arises once.
A circuit on the original groups is a typed circuit of type $[d]$ in these variables, so that its coefficient array is indexed by the same tuples $u$ as $F$.

The theorem says that when the modular activity is bounded by a small constant, the residue array and the quotient array have circuits of subdense size, and the number of terms enters only through a fixed power.

\begin{headline}
\begin{theorem}\label{src:11.4:thm1}
Let $r$ be fixed and assume that $a(u)\le r$ at every index $u$.
\begin{enumerate}[label=(\roman*)]
\item If $r\le 3$, there is a deterministic algorithm constructing division-free integer circuits $Q,R$ on the original groups with
\[
F=bQ+R,\qquad 0\le R[u]<b,
\]
and a zero test modulo $b$ which, on rejection, returns an index $u$ of the original array with nonzero residue $R[u]$.
\item For fixed $r=4$, the same holds under $h=\max_B\abs{B}\le(3/4-\xi)d$ for fixed $\xi>0$.
\item The construction time, the binary encoding length of the output circuits, and the time of the zero test and of the witness search are bounded by
\begin{equation}\label{eq:S16b:compiler-bound}
\poly(L,N,d,b,\log(2m))\;+\;b^{O(r)}(N+2)^{O(r)}\,\poly(d,\log(2m),\log(2b))\,m^{(1-\epsilon)d},
\end{equation}
where $\epsilon>0$ depends only on $r$ and $\eta$, and also on $\xi$ in the case $r=4$.
\item More generally, \cref{src:11.3:thm2} supplies the same conclusion for fixed $r$ whenever all lists of up to $r$ of the supplied partitions have density of free triples bounded below by a fixed positive constant.
\item The activity promise can itself be tested within the bound \eqref{eq:S16b:compiler-bound} for $r=2$ on arbitrary admissible scopes, and for $r=3$ when $h\le(3/4-\xi)d$.
In general the test requires the density premise of (iv) also for lists of $r+1$ partitions.
On a failed promise check there is no zero conclusion.
\end{enumerate}
\end{theorem}
\end{headline}

In part (iv) we use the notion of \cref{sec:src:11.3}: an ordered triple of groups is free for a list of partitions if no block of any of the partitions contains all three entries, and the density of free triples is their fraction among all $d^3$ ordered triples.

\begin{remark}\label{src:11.4:rem1}
The first term of \eqref{eq:S16b:compiler-bound} pays for reading the input.
In this term the degree of the polynomial in $L$ can be taken to be one, up to ordinary logarithmic indexing, arithmetic at the leaves, and an overhead polynomial in $b$ and $d$.
For this one processes each table entry and each gate of a scalar DAG once, with sharing, and does not multiply the input size by the number of coefficient probes.
Thus for the usual explicit tables with entries of bounded size the input cost is itself subdense.
For $d=2$ all legal scopes are singletons and the corresponding computations factor directly.
\end{remark}

The proof has three parts.
Each term $P_a$ is split on its own as $bQ_a+W_a$, where the array $W_a$ holds the canonical residues of $P_a$; this is local work on the factor tables.
The residue of the sum $F$ at an index $u$ is then a function of the residues $W_1[u],\dots,W_N[u]$ alone, and by the promise at most $r$ of them are nonzero.
An inclusion and exclusion over sets of terms writes this function as a sum of contributions of sets $S$ of at most $r$ terms.
The contribution of $S$ depends only on the residues of the terms in $S$ and vanishes unless all of these are nonzero.
What is left is to know, for each such $S$ and each tuple $c$ of nonzero residues, the set of indices at which the terms of $S$ have the residues $c$.
The indicator array of this set is computed by the contraction of \cref{src:11.3:thm2}, carried out over a small algebra whose basis elements are the residue tuples.
The carry of the sum, which is the difference between the quotient of $F$ and the sum of the quotients of the terms, is handled in the same way as the residue.

\subsubsection{Residues and carries of one term}

We begin with a single scalar and then pass to tables and to products of tables.

\begin{lemma}\label{src:11.4:lem1}
For each value $z$ computed at a gate of an input scalar DAG one can compute its canonical residue $v_z\in[0,b-1]$ and construct a division-free scalar DAG for an integer $q_z$ with $z=bq_z+v_z$.
At a multiplication,
\begin{equation}\label{eq:S16b:carry-product}
q_{xy}=bq_xq_y+q_xv_y+q_yv_x+\floor{v_xv_y/b} ,
\end{equation}
and for a sum or difference one uses $q_x\pm q_y+\floor{(v_x\pm v_y)/b}$.
The new DAGs share gates in the same way as the input.
The shared update costs polynomial bit overhead in the encoded leaf lengths and in $\log b$, not in the expanded intermediate heights.
\end{lemma}

\begin{proof}
A leaf is an explicit integer, and Euclidean division by $b$ gives its residue and its quotient.
At a multiplication gate with inputs $x=bq_x+v_x$ and $y=bq_y+v_y$ we have
\[
xy=b\bigl(bq_xq_y+q_xv_y+q_yv_x\bigr)+v_xv_y ,
\qquad v_xv_y=b\floor{v_xv_y/b}+\bigl(v_xv_y \bmod b\bigr),
\]
which gives \eqref{eq:S16b:carry-product} and $v_{xy}=v_xv_y\bmod b$.
At a sum or difference, $x\pm y=b(q_x\pm q_y)+(v_x\pm v_y)$, the integer $v_x\pm v_y$ lies between $-(b-1)$ and $2(b-1)$, and removing $b\floor{(v_x\pm v_y)/b}$ from it leaves the canonical residue.
The residues and the floors are computed explicitly, on integers of absolute value below $b^2$.
The quotient $q_z$ is never evaluated.
It is represented by a constant number of new gates attached to the gates for $q_x$ and $q_y$, with the explicit residues and floors as constants.
Hence the cost at a gate is polynomial in $\log b$, and at a leaf polynomial in its encoded length and in $\log b$.
\end{proof}

Let $f=f_{a,B}$ be one factor table.
\Cref{src:11.4:lem1} gives for each entry a residue $v_f[u_B]$ and a scalar DAG for the carry $q_f[u_B]$, with $f[u_B]=bq_f[u_B]+v_f[u_B]$.
We turn the residue table into $b$ typed polynomials
\[
E_{B,c}=\sum_{u_B:\ v_f[u_B]=c}x_{u_B},\qquad c=0,1,\dots,b-1 ,
\]
so that $E_{B,c}$ encodes the indicator array of the entries with residue $c$.
We turn the carry table into the typed polynomial $C_B=\sum_{u_B}q_f[u_B]\,x_{u_B}$, with the scalar carry DAGs as coefficients.

\begin{lemma}\label{src:11.4:lem2}
For each term $a$ one can construct typed division-free circuits for two arrays $Q_a$ and $W_a$ with
\[
P_a=bQ_a+W_a ,
\]
where $W_a[u]\in[0,b-1]$ is the canonical residue of $P_a[u]$ modulo $b$.
Combining the product already assembled with one further factor takes at most $b^2$ gates, up to bounded polynomial overhead, and the whole construction is at the scale of the input.
The construction is valid even if multiplying nonzero residues produces residue zero.
\end{lemma}

\begin{proof}
We assemble the product $P_a$ one factor at a time.
For the product of the factors assembled so far, which lives on the union of their scopes, we keep the following data and update them at each step; to keep the notation light we give them the names of their final values.
There are $b$ typed polynomials $D_c$, the residue indicators, where $D_c$ encodes the indicator array of the indices at which the product has residue $c$.
The canonical residue polynomial is $W_a=\sum_c cD_c$.
There is a typed circuit for a quotient polynomial $Q_a$, such that the product assembled so far equals $bQ_a+W_a$.
For the first factor, on a block $B$, we start with $D_c=E_{B,c}$ and $Q_a=C_B$.

When multiplying by another factor, on a block $B$ disjoint from the scopes already used, we update
\begin{equation}\label{eq:S16b:indicator-update}
D'_c=\sum_{ij\equiv c \pmod b}D_iE_{B,j} .
\end{equation}
The quotient polynomial is updated by the scalar identity \eqref{eq:S16b:carry-product}, with the local new carry $\sum_{i,j}\floor{ij/b}D_iE_{B,j}$ in place of the last scalar floor:
\begin{equation}\label{eq:S16b:quotient-update}
Q'_a=b\,Q_aC_B+Q_a\sum_{j}jE_{B,j}+C_BW_a+\sum_{i,j}\floor{ij/b}\,D_iE_{B,j} .
\end{equation}
To check the two formulas, fix an index of the old product and a tuple $u_B$, and let $w$ and $v$ be the residues of the old product and of the new factor there, and $Q$ and $q$ their quotients.
The new product equals $(bQ+w)(bq+v)=b\bigl(bQq+Qv+qw+\floor{wv/b}\bigr)+(wv\bmod b)$.
Since the scopes are disjoint, ordinary polynomial multiplication gives the coordinatewise products in this update.
So the four summands of \eqref{eq:S16b:quotient-update} have the coefficients $bQq$, $Qv$, $qw$ and $\floor{wv/b}$ at this index, and $D'_c$ has coefficient one there when $wv\equiv c$ and zero otherwise.
The case $wv\equiv 0$ with $w$ and $v$ both nonzero needs no separate treatment: such an index is counted by $D'_0$.

The $b^2$ products $D_iE_{B,j}$ are shared between \eqref{eq:S16b:indicator-update} and \eqref{eq:S16b:quotient-update}, so at most $b^2$ multiplication gates per combination suffice, up to bounded polynomial overhead for the additions and the remaining products.
All multiplications join disjoint types and all additions combine equal types.
The polynomials $E_{B,c}$ and $C_B$ of a factor have together two monomials for each table entry.
After the last factor we have $P_a=bQ_a+W_a$ with $W_a[u]$ the canonical residue, all at a cost at the scale of the input.
\end{proof}

\subsubsection{Joint histograms of nonzero residues}

Fix a set $S\subseteq[N]$ of $k\le r$ term indices.
For a tuple $c\in\{1,\dots,b-1\}^S$ of nonzero residues, one for each term of $S$, consider the set of indices at which the terms of $S$ have these residues.
Its indicator array is encoded by the typed polynomial
\begin{equation}\label{eq:S16b:histogram}
H_{S,c}(x)=\sum_{u:\ (W_a[u])_{a\in S}=c}x_u,\qquad c\in\{1,\dots,b-1\}^S .
\end{equation}
With every variable set to one, $H_{S,c}(1)$ is the number of such indices, so the numbers $H_{S,c}(1)$ form the joint histogram of the nonzero residues of the terms in $S$.
To compute all the $H_{S,c}$ at once we run the contraction of \cref{src:11.3:thm2} over an algebra that keeps track of residue tuples.
In \cref{sec:src:11.3} this role was played by a group algebra.
Here the nonzero residues are not a group, and the following algebra replaces it.

\begin{definition}\label{src:11.4:def1}
Let $S$ be a set of $k$ term indices, and write $\Z[x]$ for the polynomial ring in all the variables $x_{i,j}$.
The residue algebra of $S$ is the free $\Z[x]$-module with basis $e_c$ for $c\in\{1,\dots,b-1\}^S$, with the multiplication
\[
e_ce_{c'}=
\begin{cases}
e_{cc'\bmod b},&\text{if every component of $cc'$ is nonzero modulo $b$,}\\
0,&\text{otherwise,}
\end{cases}
\]
where $cc'$ is the componentwise product of the two tuples.
\end{definition}

The next lemma checks that this rule defines an algebra and describes products of several basis elements.

\begin{lemma}\label{src:11.4:lem3}
The multiplication of \cref{src:11.4:def1} is commutative and associative, and the unit is indexed by the all-ones tuple.
The residue algebra is the quotient of the multiplicative monoid algebra of $(\Z/b\Z)^S$ by the ideal spanned by the tuples with at least one zero coordinate.
In particular it does not require that nonzero residues be units, and its rank is $(b-1)^k$.
A product $e_{c^{(1)}}\cdots e_{c^{(n)}}$ of basis elements equals $e_c$, with $c$ the componentwise product of the tuples modulo $b$, if every component of $c$ is nonzero, and it equals zero otherwise.
\end{lemma}

\begin{proof}
The set $(\Z/b\Z)^S$ is a commutative monoid under componentwise multiplication, and its unit is the all-ones tuple.
Consider the tuples with at least one zero coordinate.
The product of such a tuple with any tuple again has a zero coordinate, because a zero multiplicative component can never become nonzero again.
Hence these tuples span an ideal of the monoid algebra over $\Z[x]$.
The quotient is free on the classes of the remaining tuples, which are the tuples in $\{1,\dots,b-1\}^S$, so its rank is $(b-1)^k$.
The class of a product $cc'$ is $e_{cc'\bmod b}$ when all components of $cc'$ are nonzero and is zero otherwise, which is the rule of \cref{src:11.4:def1}.
Commutativity, associativity and the unit are inherited from the monoid algebra, and the statement on longer products is the same computation with $n$ factors.
No residue was inverted.
\end{proof}

Over this algebra one contraction computes all the histograms of $S$.

\begin{lemma}\label{src:11.4:lem4}
Let $S$ be a set of $k\le r$ term indices such that the list of partitions $(\pi_a)_{a\in S}$ satisfies the density premise of \cref{src:11.3:thm2}.
Then one can construct a typed division-free circuit on the original groups that computes all the polynomials $H_{S,c}$ of \eqref{eq:S16b:histogram}.
The total encoding cost is the subdense bound of \cref{src:11.3:thm2}, with an extra factor $b^{O(k)}$ for the arithmetic of the residue algebra.
Running the circuit with all variables equal to one produces the integer joint histogram
\[
H_{S,c}(1)=\abs{\{u:\ (W_a[u])_{a\in S}=c\}} ,\qquad c\in\{1,\dots,b-1\}^S,
\]
with bit height polynomial in $d\log m$ and $k\log b$.
\end{lemma}

\begin{proof}
For every factor $f_{a,B}$ of a selected term $a\in S$ we form a table $\widehat f_{a,B}$ with entries in the residue algebra of $S$.
An entry of residue $v$ is replaced by zero if $v=0$, and otherwise by the basis element whose $a$-component is $v$ and whose other components are one.
Fix an index $u$ and multiply the entries $\widehat f_{a,B}[u_B]$ over all $a\in S$ and all $B\in\pi_a$.
If one of them is zero the product is zero, and then the corresponding $W_a[u]$ is zero.
Otherwise \cref{src:11.4:lem3} applies: the $a$-component of the componentwise product is the product of the residues of the factors of the term $a$ at $u$, which is $W_a[u]$ modulo $b$.
So the product is $e_c$ with $c=(W_a[u])_{a\in S}$ if all these residues are nonzero, and zero otherwise.
This includes the indices at which every factor of a term has a nonzero residue while the product of the residues is zero.
Consequently
\begin{equation}\label{eq:S16b:alg-sum}
\sum_{u}\Bigl(\prod_{a\in S}\ \prod_{B\in\pi_a}\widehat f_{a,B}[u_B]\Bigr)x_u=\sum_{c}H_{S,c}(x)\,e_c .
\end{equation}
The left side is a contraction of the kind treated in \cref{src:11.3:thm2}, with tables over the residue algebra and with the monomial $x_u$ as an additional weight.
We follow the construction of that theorem and insert the variables.

Apply \cref{src:11.3:lem1} to the list $(\pi_a)_{a\in S}$.
It gives pairwise disjoint sets $A_1,A_2,A_3\subseteq[d]$ of equal size $s$ such that every block of each of these partitions is disjoint from at least one $A_i$.
Let $W=[d]\setminus(A_1\cup A_2\cup A_3)$.
This set of groups is unrelated to the residue polynomials $W_a$, which always carry a term index.
Fix an assignment of labels on $W$.
After this conditioning each table depends on the labels of at most two of the three chunks, and we assign it to a pair of chunks that covers its remaining scope.
Write $n=m^s$ and form three $n\times n$ matrices $M_{12},M_{23},M_{13}$ over the residue algebra.
The rows and columns of $M_{ij}$ are indexed by the label tuples on $A_i$ and on $A_j$, and an entry is the product of the conditioned tables assigned to the pair $ij$ at these labels.
The variables are inserted as follows.
Assign each group of $A_i$ to exactly one pair matrix containing $A_i$, and multiply the variable of its label into every corresponding entry of that matrix.
For instance one matrix can carry the variables of the two chunks that index its rows and columns, and another matrix the variables of the remaining chunk.
If a chunk has no factor assigned to the chosen pair, the matrix entry still carries the variable, and an empty product of factors is one.

Now form the scalar
\[
\sum_{i,k}(M_{12}M_{23})_{ik}(M_{13})_{ik}
\]
of \cref{src:11.3:thm2}, multiply it by the monomial of the fixed labels on $W$, and sum over the assignments on $W$.
Expanding the contraction, the summation runs over the label tuples on $A_1$, $A_2$ and $A_3$, and each summand is the product of all conditioned tables at these labels times the monomial of the labels.
Every variable appears once in each surviving product.
The total is therefore the left side of \eqref{eq:S16b:alg-sum}.
The trace contraction now takes place over the residue algebra, so its coefficient of the basis element $e_c$ is the typed polynomial $H_{S,c}(x)$; the products with a zero component vanish inside the algebra.

The matrix product is computed by the recursion of Strassen with seven products \cite{Str69}.
It works over the residue algebra by ring identities and uses no division.
An element of the algebra is stored by its $(b-1)^k$ coordinates, which are polynomials.
With componentwise addition and naive convolution of the basis, one ring operation costs $b^{O(k)}$ gates on scalar polynomials.
Addition combines equal owned types, since it is applied to entries of the same matrix, and each matrix product joins disjoint owned types, since the three matrices own disjoint sets of variables.
The construction is thus an ordinary division-free circuit, and it is typed.
The table and matrix entries need only symbolic variable monomials and small residue constants.
The number of ring operations is the one counted in \cref{src:11.3:thm2}: the matrices are formed and multiplied once for each assignment on $W$, and the supplied factors are read once.
With the factor $b^{O(k)}$ per ring operation, the total encoding cost is the same subdense bound, with polynomial overhead for the finite algebra.

The case $d=2$ uses the two independent singleton sums in place of the three matrices.
All scopes are then singletons, the product in \eqref{eq:S16b:alg-sum} splits into an element depending on the label of the first group times an element depending on the label of the second, and each output variable is assigned to its own singleton sum.

Running the circuit with all variables equal to one produces the integers $H_{S,c}(1)$.
The intermediate sums of the Strassen recursion grow at most exponentially in the recursion depth, hence only linearly in bit length, and the bit height is polynomial in $d\log m$ and $k\log b$.
\end{proof}

\subsubsection{Inversion over sets of terms}

For residues $x_i\in[0,b-1]$, let $f(x)=x\bmod b$ be the canonical representative of an integer $x$, and let
\[
g(x_1,\dots,x_v)=\Bigl(\sum_ix_i-f\Bigl(\sum_ix_i\Bigr)\Bigr)\Big/ b=\Bigl\lfloor\Bigl(\sum_ix_i\Bigr)\Big/ b\Bigr\rfloor .
\]
The residue $f(\sum_ix_i)$ of a sum and its carry $g$ are integer functions of the residues.
Both are zero on the all-zero vector and unchanged by deleting a zero input.
For every nonempty $S\subseteq[N]$ and every tuple $c\in[0,b-1]^S$ define
\begin{equation}\label{eq:S16b:increments}
\Phi_S(c)=\sum_{I\subseteq S}(-1)^{\abs S-\abs I}f\Bigl(\sum_{i\in I}c_i\Bigr),\qquad
\Psi_S(c)=\sum_{I\subseteq S}(-1)^{\abs S-\abs I}\left\lfloor\frac{\sum_{i\in I}c_i}{b}\right\rfloor .
\end{equation}
These are the increments that the set $S$ contributes to the residue and to the carry beyond what its proper subsets contribute.

\begin{lemma}\label{src:11.4:lem5}
\begin{enumerate}[label=(\roman*)]
\item $\Phi_S(c)$ and $\Psi_S(c)$ vanish whenever a component of $c$ is zero.
\item For every vector $w\in[0,b-1]^N$, with $w|_S$ its restriction to $S$,
\[
f\Bigl(\sum_{a=1}^Nw_a\Bigr)=\sum_{\varnothing\ne S\subseteq[N]}\Phi_S(w|_S),\qquad
\left\lfloor\frac{\sum_{a=1}^Nw_a}{b}\right\rfloor=\sum_{\varnothing\ne S\subseteq[N]}\Psi_S(w|_S).
\]
\item If at most $r$ entries of $w$ are nonzero, both sums truncate at $\abs S\le r$, and only the sets $S$ on which all entries of $w$ are nonzero contribute.
\end{enumerate}
The same statements hold, with the same proof, when $f$ is replaced by any integer function $\theta$ of the sum with $\theta(0)=0$, in particular by the indicator $\mathbf{1}_{f(\sum c_i)\ne 0}$.
\end{lemma}

\begin{proof}
(i) Suppose $c_j=0$ for some $j\in S$.
Pair each subset $I\subseteq S$ not containing $j$ with $I\cup\{j\}$.
The two subsets give the same sum $\sum_{i\in I}c_i$, hence the same value of $f$ and of the floor, and they enter with opposite signs.
So the terms cancel in pairs.

(ii) This is inversion over the Boolean lattice of subsets of $[N]$.
Expanding the right side, the coefficient of the summand for $I$ is $\sum_{S\supseteq I}(-1)^{\abs S-\abs I}$, which is zero except for the full set $I=[N]$.
The empty set $S$ may be omitted because its summand $f(0)$ is zero.
The same computation applies to the floor.

(iii) By (i) a set $S$ contributes only if $w_a\ne0$ for all $a\in S$, and there are at most $r$ such indices $a$.
\end{proof}

Under the activity promise the sums of \cref{src:11.4:lem5} thus truncate at $\abs S\le r$ even when there are arbitrarily many nonzero integer products.
Define
\begin{equation}\label{eq:S16b:RQ}
R=\sum_{1\le\abs S\le r}\ \sum_c\Phi_S(c)H_{S,c},\qquad
Q=\sum_{a=1}^NQ_a+\sum_{1\le\abs S\le r}\ \sum_c\Psi_S(c)H_{S,c} ,
\end{equation}
where $c$ runs over $\{1,\dots,b-1\}^S$.

\begin{example}\label{src:11.4:ex1}
For a single term, $\Phi_{\{a\}}(c)=c$ and $\Psi_{\{a\}}(c)=0$.
So for $r=1$, when the terms have disjoint supports modulo $b$, the formulas \eqref{eq:S16b:RQ} read $R=\sum_aW_a$ and $Q=\sum_aQ_a$.
For two terms, $\Phi_{\{a,a'\}}(c_1,c_2)=f(c_1+c_2)-c_1-c_2$, which is $-b$ if $c_1+c_2\ge b$ and zero otherwise, and $\Psi_{\{a,a'\}}(c_1,c_2)$ is one if $c_1+c_2\ge b$ and zero otherwise.
The pair corrections thus subtract $b$ from the residue and add one to the quotient at the indices where the two residues overflow.
\end{example}

\begin{proof}[Proof of \cref{src:11.4:thm1}]
Assume first that $r\le3$.
By \cref{src:11.3:thm3} every list of at most three of the supplied partitions has density of free triples at least $\eta^3/3$, so \cref{src:11.4:lem4} applies to every set $S$ of at most $r$ terms.
Let $Q_a,W_a$ be the circuits of \cref{src:11.4:lem2} and define $R$ and $Q$ by \eqref{eq:S16b:RQ}.

Fix an index $u$ and put $w_a=W_a[u]$.
By the promise at most $r$ of the $w_a$ are nonzero.
The coefficient of $x_u$ in $H_{S,c}$ is one if $(w_a)_{a\in S}=c$ and zero otherwise.
Hence the coefficient of $x_u$ in $\sum_c\Phi_S(c)H_{S,c}$ is $\Phi_S(w|_S)$ when all $w_a$ with $a\in S$ are nonzero, and it is zero otherwise; in the second case $\Phi_S(w|_S)=0$ as well, by \cref{src:11.4:lem5}.
The same holds for $\Psi_S$.
By the truncated inversion of \cref{src:11.4:lem5},
\[
R[u]=f\Bigl(\sum_aw_a\Bigr),\qquad Q[u]=\sum_aQ_a[u]+\left\lfloor\frac{\sum_aw_a}{b}\right\rfloor .
\]
Since $F[u]=\sum_aP_a[u]=b\sum_aQ_a[u]+\sum_aw_a$, this gives $F[u]=bQ[u]+R[u]$ and $0\le R[u]<b$.
So the coefficients of $R$ are the canonical residues, and $F=bQ+R$ holds coefficientwise over the integers.
Neither expression divides a circuit by $b$.

For the cost, the circuits $Q_a$ and $W_a$ are obtained at the scale of the input, which is the first term of \eqref{eq:S16b:compiler-bound}.
The weights $\Phi_S(c)$ and $\Psi_S(c)$ are bounded explicit integers, and they cost bits and time polynomial in $b^r$, $2^r$, $r$ and $\log b$.
There are at most $(N+2)^r$ subset contractions, each of the cost stated in \cref{src:11.4:lem4}.
This proves \eqref{eq:S16b:compiler-bound}, including the circuit output.

For zero testing use the analogous increments for the indicator $\mathbf{1}_{f(\sum c_i)\ne0}$, and evaluate \eqref{eq:S16b:histogram} with all variables equal to one.
By the last sentence of \cref{src:11.4:lem5} this gives
\[
\abs{\{u:\ R[u]\ne0\}}=\sum_{1\le\abs S\le r}\ \sum_c\Bigl(\sum_{I\subseteq S}(-1)^{\abs S-\abs I}\,\mathbf{1}_{f(\sum_{i\in I}c_i)\ne0}\Bigr)H_{S,c}(1) ,
\]
the nonnegative number of indices at which $F$ is nonzero modulo $b$.
It is zero if and only if $F\equiv0\pmod b$.
To find a witness, restrict the labels of one group to half of its alphabet, by setting to zero the excluded entries of the factor containing that group in every term.
Label restriction preserves the partitions, the scopes and the activity bound, and the residue array of the restricted input is the restriction of $R$.
So bisection, keeping at each step a half with a positive count, gives an original label tuple with nonzero residue using $O(d\log(2m))$ calls.

For $r=4$ and $h\le(3/4-\xi)d$, \cref{src:11.3:thm3} gives a positive lower bound, depending only on $\xi$, on the density of free triples of every list of four of the partitions, and the argument is the same.
In the situation of (iv) the density is a hypothesis and again the argument is the same.
In each case $\epsilon$ is the constant of \cref{src:11.3:thm2}.

It remains to test the promise.
The activity is at most $r$ at every index if and only if no index has $r+1$ terms with nonzero residue, that is, if and only if $H_{S,c}(1)=0$ for every set $S$ of $r+1$ terms and every $c\in\{1,\dots,b-1\}^S$.
So to verify the activity one computes all histograms of $r+1$ terms, when those contractions are available, and checks that all their counts are zero.
This is equivalent to the promise even when local entries that are not units multiply to zero, because the residue algebra keeps the residue of the product of the factors and not the residues of the single factors.
For $r=2$ the histograms of three terms are available on arbitrary admissible scopes, and for $r=3$ the histograms of four terms are available when $h\le(3/4-\xi)d$, both by \cref{src:11.3:thm3}.
In general one needs the density premise for lists of $r+1$ partitions.
If the check fails, the formulas \eqref{eq:S16b:RQ} are not justified and no conclusion about zero is drawn.
\end{proof}

\begin{remark}\label{src:11.4:rem2}
The output circuit extends \cref{src:7.4} in a different parameter direction.
No preliminary reduction of large scopes to tiny scopes is needed, the exponent of the number of terms is fixed for fixed $r$, the result includes composite moduli, and large signed scalar intermediates are allowed.
The theorem is neither a general procedure for division by $b$ on compact arbitrary mixed-cut inputs nor an unrestricted theorem on MCZ, the mixed-cut zero testing problem of \cref{src:10.1}.
For growing $b$ the explicit polynomial dependence on $b$ in \eqref{eq:S16b:compiler-bound} must be charged, and it is not polynomial in $\log b$ only.
\end{remark}

\subsection{Free triples for five, six and seven partitions}
\label{sec:src:11.5}

The contraction of \cref{src:11.3:thm2}, and with it \cref{src:11.3:thm4,src:11.4:thm1}, rests on one geometric premise: a fixed positive fraction of the triples of groups must be free for the list of partitions at hand.
\Cref{src:11.3:thm3} proved this premise for three partitions at every admissible scope, and for four partitions when no block contains more than the fraction $3/4-\xi$ of the groups.
For a general number $q$ of partitions, \cref{sec:src:11.3} has only the union bound $\gamma\ge1-q(h/d)^2$, which is positive when the blocks are smaller than $d/\sqrt q$.
Each further partition that the geometry can handle raises by one the number of simultaneously active terms that the algorithms accept.
In this subsection we extend the premise to lists of five, six and seven partitions, with explicit bounds on the block size that are larger than the union bound allows.
We also show that for seven partitions the method cannot reach blocks that contain half of the groups.

\subsubsection{Statements and consequences}\label{sec:src:11.5.1}

We recall the notion from \cref{sec:src:11.3}.
Call an ordered triple of groups free for a list of partitions if no block of any partition contains all three entries.
Let $\gamma$ be its density among $[d]^3$, that is, the fraction of the $d^3$ ordered triples that are free.
Repetitions are allowed, so a triple may contain the same group twice.
Put
\[
\rho_5=309/500,\qquad\rho_6=543/1000,\qquad\rho_7=459/1000 .
\]
These numbers bound the fraction of the groups that a single block may contain.
The theorem states that below these fractions the free triples have a positive density that does not depend on $d$.

\begin{theorem}\label{src:11.5:thm1}
Let $q\in\{5,6,7\}$.
\begin{enumerate}[label=(\roman*)]
\item For fixed $0<\xi<\rho_q$, every list of at most $q$ partitions of $[d]$ with maximum block size $h\le(\rho_q-\xi)d$ has density of free triples at least $\gamma_0(q,\xi)>0$.
The density guarantee is uniform in $d$.
\item At the unrelaxed thresholds $h\le\rho_qd$ a free triple always exists.
\end{enumerate}
\end{theorem}

The strict fixed margin $\xi$ is used for the density claim only.

Combined with the results of \cref{sec:src:11.3,sec:src:11.4}, the theorem gives algorithms for inputs with up to seven simultaneously active terms.
We say that an input has activity depth at most $r$ when at most $r$ of its terms are nonzero at every index, where nonzero is read modulo $b$ in the integer setting of \cref{sec:src:11.4}.
By the contraction of $q$ partition products we mean the scalar $\sum_u\prod_{a=1}^q\prod_{B\in\pi_a}f_{a,B}(u_B)$ computed in \cref{src:11.3:thm2}.

\begin{corollary}\label{src:11.5:cor1}
Let $q\in\{5,6,7\}$, fix $0<\xi<\rho_q$, and assume that all scopes have size at most $(\rho_q-\xi)d$.
\begin{enumerate}[label=(\roman*)]
\item The contraction of any $q$ explicitly supplied partition products over a commutative ring can be computed deterministically in $\poly(d)\,m^{(1-\epsilon)d}$ ring operations for fixed $\epsilon>0$.
The bit charges for integer tables, and for tables in an integer algebra of bounded rank, are those of \cref{src:11.3:thm2}.
Unequal alphabets may be padded.
For $d=2$ the singleton contraction is immediate, and for $d=1$ there are no nonempty legal scopes under the displayed hypotheses.
\item For a mixed-cut sum of $N$ products over a fixed prime field, the algorithm of \cref{src:11.3:thm4} handles simultaneous activity at most $q$ in time
\[
(N+2)^{O(q)}\,\poly(d,\log(2m))\,m^{(1-\epsilon)d},
\]
returning a nonzero coefficient of the original array on rejection.
\item More generally, for integer factor tables or scalar DAGs and an arbitrary supplied integer modulus $b\ge2$, the compiler of \cref{src:11.4:thm1} constructs division-free integer circuits with $F=bQ+R$ and $0\le R[u]<b$, and a zero test with witness modulo $b$, at the bound \eqref{eq:S16b:compiler-bound} with $r=q$.
In particular the explicit factor $b^{O(q)}$ is charged, and no factorization of $b$ and no hypothesis on expanded scalar heights is needed.
\end{enumerate}
The activity promise can be verified in the same time if the geometry holds for lists of $q+1$ terms.
For example, depth four is efficiently verifiable under the bound for five partitions, depth five under the bound for six, and depth six under the bound for seven.
At a failed promise check no zero conclusion is drawn.
\end{corollary}

\begin{proof}
(i) By \cref{src:11.5:thm1} the list of the $q$ partitions has density of free triples at least $\gamma_0(q,\xi)$.
\Cref{src:11.3:lem1} then gives the three chunks and \cref{src:11.3:thm2} the contraction, with its bit charges and its conventions for $d\le2$.

(ii) This is the general clause of \cref{src:11.3:thm4}.
Its premise is a fixed positive lower bound on the density of free triples of every list of up to $q$ of the supplied partitions, and \cref{src:11.5:thm1} covers lists of at most $q$ partitions.

(iii) This is part (iv) of \cref{src:11.4:thm1} with $r=q$.

For the last statement recall from the proof of \cref{src:11.4:thm1} that the promise of depth $r$ is verified through the joint histograms of all sets of $r+1$ terms.
These require the contraction for lists of $r+1$ partitions.
Depth four thus needs the density for five partitions, depth five for six, and depth six for seven.
\end{proof}

The verification bounds may therefore be more restrictive than the corresponding promised algorithm bounds.
For instance the algorithm for depth four needs only the bound $3/4-\xi$ of \cref{src:11.3:thm3} on the block sizes, while the verification of depth four needs the bound $\rho_5-\xi$.

\begin{remark}\label{src:11.5:rem1}
These consequences are available even with arbitrary crossing partitions, that is, when the partitions of different terms cut across each other in any way, and with arbitrary $N$.
For each fixed activity depth the exponent of $N$ is constant.
They do not assume that the resulting tensor is sparse.
They are restricted algorithms, and they do not supply the general premise of the transfer of \cite{CGGM26} described in \cref{sec:src:21.10}.
\end{remark}

\subsubsection{A necessary condition from shared blocks}\label{sec:src:11.5.2}

We prove \cref{src:11.5:thm1} by contradiction.
Assuming that a list of partitions has no free triple, we derive inequalities between the block sizes that fail at the stated fractions.
The first inequality comes from counting, for two random groups, the partitions in which the two groups lie in the same block.

Use the uniform probability on the finite group set.
In partition $i$ let $p_{i,B}=\abs B/d$ be the mass of the block $B$, and let $a_i=\sum_Bp_{i,B}^2$.
The number $a_i$ is the probability that two independent uniform groups lie in the same block of partition $i$; we call it the collision probability of the partition.
For independent uniform groups $X,Y$, write $S$ for the number of partitions in which they belong to the same block.
Then $\mathbb{E}S=\sum_ia_i$.

Without free triples, any two groups must share blocks that together cover everything.

\begin{lemma}\label{src:11.5:lem1}
Suppose that a list of partitions of $[d]$ has no free triple.
Then for any pair of groups $X,Y$, the union of the blocks shared by $X$ and $Y$, one for each partition in which they lie in the same block, is the whole group set.
If moreover all block masses are at most $\rho<1$, then $S\ge2$ and $S\rho>1$ for every pair.
\end{lemma}

\begin{proof}
Suppose the union of the shared blocks is not the whole group set, and let $Z$ be a third group outside the union.
In a partition in which $X$ and $Y$ share a block, that block does not contain $Z$.
In a partition in which they do not share a block, no block contains both $X$ and $Y$.
So no block of any partition contains all three, and $Z$ completes a free triple, a contradiction.
The argument includes the case in which $X$ and $Y$ share no block at all, where the union is empty.

Now let all block masses be at most $\rho<1$.
The empty union and a single block are both smaller than the group set, so $S\ge2$.
The $S$ shared blocks have the common group $X$, so their union has fewer than $S\rho d$ elements.
Since the union has $d$ elements, $S\rho>1$.
\end{proof}

The collision probability of one partition is largest when the masses are as unequal as the bound $\rho$ allows.

\begin{lemma}\label{src:11.5:lem2}
Let $0<\rho\le1$.
The maximum possible collision probability of a pair in a single partition whose block masses are at most $\rho$ is
\[
A(\rho)=k\rho^2+(1-k\rho)^2,\qquad k=\floor{1/\rho} .
\]
In fact any finite list of nonnegative masses with sum one, each at most $\rho$, has sum of squares at most $A(\rho)$.
\end{lemma}

\begin{proof}
Take any two positive masses strictly below $\rho$, and move as much mass as possible from the smaller to the larger until one of them is zero or $\rho$.
This cannot decrease the sum of squares: moving $\delta\ge0$ from a mass $y$ to a mass $x\ge y$ changes the sum of squares by $2\delta(x-y)+2\delta^2\ge0$.
Each such step lowers the number of masses that lie strictly between zero and $\rho$.
Repetition therefore terminates, for any finite number of blocks, with at most one mass strictly between zero and $\rho$.
The final list consists of $k$ masses equal to $\rho$, one mass $1-k\rho$, and zeros, which is the displayed extremizer.
\end{proof}

The two lemmas combine into a condition on $q$ and $\rho$.

\begin{lemma}\label{src:11.5:lem3}
Let $0<\rho<1$.
If a list of at most $q$ partitions of $[d]$ with all block masses at most $\rho$ has no free triple, then
\begin{equation}\label{eq:S16b:necessary}
qA(\rho)\ge\floor{1/\rho}+1 .
\end{equation}
\end{lemma}

\begin{proof}
By \cref{src:11.5:lem1} the integer $S$ exceeds $1/\rho$ for every pair of groups, so $S\ge\floor{1/\rho}+1$ always, and hence $\mathbb{E}S\ge\floor{1/\rho}+1$.
On the other hand $\mathbb{E}S=\sum_ia_i\le qA(\rho)$ by \cref{src:11.5:lem2}.
\end{proof}

Condition \eqref{eq:S16b:necessary} already supplies a fixed density guarantee for any fixed $q$ and any scope fraction $\rho$ lying strictly below some fraction $\rho'$ for which \eqref{eq:S16b:necessary} fails.
This follows from the sampling argument of \cref{sec:src:11.5.4} and is stated there as \cref{src:11.5:cor2}.
It improves the earlier union bound, which requires $q\rho^2<1$, in many ranges.

For $q=7$ and $\rho=459/1000$ we have $k=2$ and $7A(\rho)=2.996602<3$.
So \eqref{eq:S16b:necessary} fails, and every list of at most seven partitions with block masses at most $\rho_7$ has a free triple.
This proves the assertion of existence for seven partitions.
In this range one may more generally take any fraction strictly below $(1+1/\sqrt7)/3$.
Indeed for $1/3<\rho\le1/2$ we have $k=2$ and $A(\rho)=6\rho^2-4\rho+1$, and $7A(\rho)<3$ is equivalent to $21\rho^2-14\rho+2<0$, whose larger root is $(1+1/\sqrt7)/3$.

For $\rho>1/2$ we have $k=1$ and $A(\rho)\ge1/2$, so \eqref{eq:S16b:necessary} holds for every $q\ge4$ and excludes nothing.
The range $\rho\ge1/2$ is the one in which a partition may consist of two blocks of half the groups each.
For $q=5$ and $q=6$ this range can be entered by a stronger bound, which we derive next.

\subsubsection{Five and six partitions}\label{sec:src:11.5.3}

Two further properties of a list without free triples enter when blocks may contain more than half of the groups.
Firstly, two groups that share blocks in only two partitions force these two blocks to cover the whole group set, and this is a rare event.
Secondly, if the collision probabilities $a_i$ are all close to their maximum, then every partition is close to a partition into two blocks, and most groups are described by a binary word with one bit for each partition.
A bound on the size of binary codes of small diameter then forces many pairs of groups to share a block in every partition.
The two properties together give an inequality that fails at $\rho_5$ and at $\rho_6$.

Assume $1/2\le\rho<1$, let $A=A(\rho)=\rho^2+(1-\rho)^2$, and again suppose that there is no free triple, for a list of at most $q$ partitions whose block masses are at most $\rho$.
If the list has fewer than $q$ partitions we repeat one of them until there are $q$; this changes neither the block masses nor the set of free triples.
We keep the notation $a_i$ and $S$ and write
\[
t=qA-\mathbb{E}S=\sum_i(A-a_i)\ge0,\qquad P_q=\Pr(S=q) .
\]
The number $t$ is the total deficit of the collision probabilities below their maximum, and $P_q$ is the probability that two random groups share a block in every partition.
For a real number $z$ we write $z_+=\max(z,0)$.
These assumptions and this notation are in force in all lemmas of this subsection.

The first lemma bounds the probability that two groups share blocks in only two partitions.

\begin{lemma}\label{src:11.5:lem4}
For any fixed pair of partitions there is at most one pair of covering blocks, one block from each partition, with nonempty intersection.
Consequently
\begin{equation}\label{eq:S16b:two-shared}
\Pr(S=2)\le\binom q2(2\rho-1)^2 .
\end{equation}
\end{lemma}

\begin{proof}
Let $B$ and $C$ be blocks of the two partitions with $B\cup C=[d]$ and $B\cap C\ne\varnothing$.
A second covering pair with the same block in one partition, say $B$, is impossible: its other block would contain the complement of $B$, which is nonempty, and so would $C$, while distinct blocks of the other partition are disjoint.
If both blocks of a second covering pair differ from $B$ and $C$, a point of $B\cap C$ belongs to neither of them, a contradiction.

If $S=2$ for a pair $X,Y$, the two shared blocks must cover the whole group set by \cref{src:11.5:lem1}, and they intersect because both contain $X$.
So they form the unique pair just described for the two partitions in which $X$ and $Y$ agree, and both groups lie in its intersection.
The intersection of two covering blocks has mass at most $2\rho-1$.
Hence the event that the independent pair agrees in just those two partitions has probability at most $(2\rho-1)^2$, and summing over the $\binom q2$ pairs of partitions gives \eqref{eq:S16b:two-shared}.
\end{proof}

Since $S\ge2$ always, this bounds the deficit $t$ together with $P_q$.

\begin{lemma}\label{src:11.5:lem5}
For $q\ge3$,
\begin{equation}\label{eq:S16b:deficit}
t+(q-3)P_q\le D(\rho,q):=qA-3+\binom q2(2\rho-1)^2=\frac q2-3+2q^2(\rho-1/2)^2 .
\end{equation}
\end{lemma}

\begin{proof}
Since $S\ge2$ always, we have $S\ge3-\mathbf{1}_{S=2}+(q-3)\mathbf{1}_{S=q}$ for every pair, and taking expectations gives
\[
\mathbb{E}S\ge3-\Pr(S=2)+(q-3)P_q .
\]
Insert $\mathbb{E}S=qA-t$ and \eqref{eq:S16b:two-shared}.
For the last equality in \eqref{eq:S16b:deficit} put $\rho=1/2+z$; then $A=1/2+2z^2$ and $(2\rho-1)^2=4z^2$, so that $qA-3+\binom q2(2\rho-1)^2=q/2-3+2qz^2+2q(q-1)z^2$.
\end{proof}

The next lemma shows that a small deficit forces the two largest blocks of a partition to carry almost all the mass.

\begin{lemma}\label{src:11.5:lem6}
If the largest two block masses of partition $i$ are $x,y$ in decreasing order and $\delta_i=A-a_i$, then
\begin{equation}\label{eq:S16b:two-blocks}
x+y\ge1-\frac{\delta_i}{1-\rho} .
\end{equation}
Consequently the groups that lie in one of the two largest blocks of every partition have total mass at least $(1-t/(1-\rho))_+$.
\end{lemma}

\begin{proof}
Every block other than the largest has mass at most $y$, and these blocks have total mass $1-x$, so $a_i\le x^2+y(1-x)$.
Also $a_i\le x\le\rho$, because every block has mass at most $x$.
Thus
\[
x+y\ge x+\frac{a_i-x^2}{1-x}=2x+1+\frac{a_i-1}{1-x} .
\]
As a function of $x\in[a_i,\rho]$ the right side is concave, so its minimum is at an endpoint.
At $x=a_i$ it equals $2a_i$, and at $x=\rho$ it equals $1-\delta_i/(1-\rho)$, as one sees by inserting $A=\rho^2+(1-\rho)^2$.
So the right side is at least $\min(2a_i,1-\delta_i/(1-\rho))$.
Since $A\ge1/2$ and $1/(1-\rho)\ge2$, the first entry is also at least the second: $1-\delta_i/(1-\rho)\le1-2(A-a_i)\le2a_i$.
This proves \eqref{eq:S16b:two-blocks}.

For the second statement, intersect the unions of the two largest blocks of every partition.
The union for partition $i$ misses mass at most $\delta_i/(1-\rho)$, so the intersection has mass at least $1-\sum_i\delta_i/(1-\rho)=1-t/(1-\rho)$.
Only the sum of the deficits is incurred, not $q$ times their individual maxima.
\end{proof}

On the intersection of \cref{src:11.5:lem6} label each group by the binary word that specifies, with one bit for each partition, in which of the two largest blocks it lies.
Two groups with the same word share a block in every partition.
The distinct words that occur have pairwise Hamming distance at most $q-2$, because $S\ge2$ for every pair of groups.
Let $M_q$ be the maximum cardinality of a family of binary words of length $q$ with pairwise Hamming distance at most $q-2$.
The following two values are proved directly and need no import from coding theory.

\begin{lemma}\label{src:11.5:lem7}
For $q=5$ and $q=6$ the maximum cardinalities are
\begin{equation}\label{eq:S16b:code-sizes}
M_5=10,\qquad M_6=22 .
\end{equation}
\end{lemma}

\begin{proof}
View words as subsets of $[q]$, a word being the set of its positions with bit one.
The Hamming distance is then the size of the symmetric difference, and we call the largest distance within a family its diameter.

Fix a coordinate and compress the family along it: move each set that contains the coordinate to its lower neighbor, the set without this coordinate, whenever the lower neighbor is absent from the family.
This preserves cardinality and cannot increase the diameter.
To see this, compare two members after the step.
If both moved or neither moved, their distance is unchanged.
If just one member of the compared pair moved and the other does not contain the coordinate, the distance drops by one.
If just one moved and the other still contains that coordinate, the distance rises by one; but then the lower neighbor of the latter was in the original family, and the distance between the original moved member and that lower neighbor is the new distance.
So the new distance occurs in the original family.

A compression that changes the family decreases the sum of the cardinalities of its members.
Repetition over all coordinates therefore ends, and it ends at a downset, a family that contains every subset of each of its members.
We may thus assume that the family is a downset of diameter at most $q-2$.
In such a family $\abs{B\cup C}\le q-2$ for any two members, because $B\setminus C$ is also present and disjoint from $C$, so that its distance from $C$ is $\abs{B\cup C}$.

Let $q=5$, so that any two members have a union of at most three elements.
If a 3-set is present all members lie within it, giving at most eight.
Otherwise all members have at most two elements, and the 2-sets are pairwise intersecting.
They form a star, in which all sets share one point, or at most the three edges of a triangle: take two intersecting edges, and if a third avoids their common endpoint it must consist of their other two endpoints; all remaining edges must meet those three, and no such edge exists.
A star has at most four edges.
So there are at most four 2-sets and at most five singletons, plus the empty set.
A full star with the singletons and the empty set attains ten.

Let $q=6$, so that any two members have a union of at most four elements.
A 4-set forces every member to be a subset of it, giving at most sixteen.
Otherwise all members have at most three elements, and the 3-sets share at least two points pairwise.
There are at most four such triples.
To see this choose two of them, $P\cup\{a\}$ and $P\cup\{b\}$ with the common pair $P$.
If all triples contain $P$ there are at most four, one for each point outside $P$.
If another does not, it must contain one member of $P$ and both $a$ and $b$, after which every triple lies in the set $P\cup\{a,b\}$ of four elements.
Each triple forbids all three pairs in its complement, since the union of the triple with such a pair has five elements.
If there are at most three triples, at least as many pairs as triples are forbidden.
If there are four, the complements of two distinct triples intersect in just two points, giving five forbidden pairs.
Therefore adding triples to the 15 possible pairs cannot increase the total count of members, which is at most $1+6+15=22$.
The family of all subsets of size at most two attains 22.
This proves \eqref{eq:S16b:code-sizes} completely.
\end{proof}

The bound on the number of words gives a lower bound on $P_q$, which we combine with \eqref{eq:S16b:deficit}.

\begin{lemma}\label{src:11.5:lem8}
Let $q\ge4$, $s=1-\rho$ and $c=(q-3)/M_q$.
Then
\[
P_q\ge\frac{(1-t/(1-\rho))_+^2}{M_q} ,
\]
and combining with \eqref{eq:S16b:deficit} gives the necessary inequality
\begin{equation}\label{eq:S16b:final}
D(\rho,q)\ \ge\ t+c\,(1-t/s)_+^2\ \ge\
\begin{cases}
c,& s\ge2c,\\
s-s^2/(4c),& s<2c .
\end{cases}
\end{equation}
\end{lemma}

\begin{proof}
The intersection of \cref{src:11.5:lem6} is divided into at most $M_q$ cells according to the binary word, and two groups in the same cell share a block in every partition.
If the cells have masses $\mu_1,\mu_2,\dots$, then $P_q\ge\sum_j\mu_j^2$, and by Cauchy's inequality on these masses $\sum_j\mu_j^2\ge(\sum_j\mu_j)^2/M_q\ge(1-t/(1-\rho))_+^2/M_q$.
With \eqref{eq:S16b:deficit} this gives the first inequality of \eqref{eq:S16b:final}.

The last inequality is the minimum of $t+c(1-t/s)_+^2$ over $t\ge0$.
On $[0,s]$ the expression is a quadratic in $t$ whose derivative vanishes at $t=s-s^2/(2c)$.
If $s\ge2c$ this point is not positive, the expression is increasing on $[0,s]$, and its minimum is the value $c$ at $t=0$.
If $s<2c$ the point lies in $(0,s)$ and completing the square gives the minimum $s-s^2/(4c)$.
Beyond $s$ the expression is $t$, which is at least $s$ and so not smaller than either value.
\end{proof}

\begin{proof}[Proof of \cref{src:11.5:thm1}(ii)]
For $q=7$ the existence of a free triple at the threshold $\rho_7$ was shown after \cref{src:11.5:lem3}.
At $q=5$ and $\rho=309/500$ we have $D=981/5000$, $s=191/500$ and $c=1/5$, so $s<2c$ and the lower bound in \eqref{eq:S16b:final} is $39919/200000>981/5000$.
At $q=6$ and $\rho=543/1000$ we have $D=16641/125000<3/22=c$ and $s>2c$.
Both contradict \eqref{eq:S16b:final}, so a list of at most $q$ partitions with block masses at most $\rho_q$ has a free triple.
Smaller scope fractions obey the same existence statement by monotonicity, since the same upper bound holds for their masses.
This proves the claimed thresholds without assumptions about binary input partitions.
The binary words occur only on a subset selected from arbitrary partitions with any number of blocks.
\end{proof}

\subsubsection{Uniform density and a limit for seven partitions}\label{sec:src:11.5.4}

It remains to pass from the existence of one free triple to a positive density, and to see how far the method can go.
The density follows from existence by sampling a bounded number of groups: a sample inherits the bound on the block sizes with good probability, hence contains a free triple, and each triple of sample positions is a uniform triple of groups.

\begin{lemma}\label{src:11.5:lem9}
Let $q\ge1$ and $0<\rho'<1$ be such that every list of at most $q$ partitions of a finite set, in which every block contains at most the fraction $\rho'$ of the set, has a free triple.
Then for every $0<\xi<\rho'$ there is an integer $L\ge3$, depending only on $q$ and $\xi$, such that every list of at most $q$ partitions of $[d]$ with maximum block size $h\le(\rho'-\xi)d$ has density of free triples
\begin{equation}\label{eq:S16b:density}
\gamma\ge\frac{1}{2\binom L3} .
\end{equation}
\end{lemma}

\begin{proof}
Sample $L$ independent uniform groups with replacement, regarded as distinct sample positions carrying the original block labels.
Each partition of the list induces a partition of the sample positions, in which two positions lie in one block when their groups do.

For any position and partition, conditional on the original block of that position, the number of the remaining $L-1$ positions sharing it is binomial with success probability at most $\rho'-\xi$.
The sample block of that position exceeds the fraction $\rho'$ of the sample only if this number exceeds $\rho'L-1$.
Once $L$ is a sufficiently large constant in $1/\xi$ we have $(\rho'L-1)/(L-1)\ge\rho'-\xi/2$, so the binomial variable must then exceed its mean by at least $\xi(L-1)/2$.
The elementary exponential bound for Bernoulli variables used in the proof of \cref{src:11.3:thm3} gives probability at most $e^{-\xi^2(L-1)/2}$ for this.
Take the union over the at most $qL$ possible representatives, each a position together with a partition, and choose $L\ge3$ large enough that the total is at most one half.

With probability at least one half, then, the induced partitions on the sample positions satisfy the bound $\rho'$, and by hypothesis they have a free triple.
Their free triple can be taken on three distinct sample positions: if it was witnessed with a repeated position, the two distinct positions already differ in every partition, so any third distinct position works.
A triple of distinct positions is free for the induced partitions if and only if the triple of their groups is free for the original list.
Each specified triple of distinct positions is independently uniformly distributed on the original groups, so it is free with probability $\gamma$.
The union bound over the $\binom L3$ triples of positions yields $1/2\le\binom L3\gamma$.
\end{proof}

\begin{proof}[Proof of \cref{src:11.5:thm1}(i)]
By part (ii), whose proof applies to partitions of any finite set, the hypothesis of \cref{src:11.5:lem9} holds with $\rho'=\rho_q$.
The lemma gives the density $\gamma_0(q,\xi)=1/(2\binom L3)$, with $L$ depending only on $q$ and $\xi$.
\end{proof}

The identical argument proves the general density corollary of \eqref{eq:S16b:necessary}.

\begin{corollary}\label{src:11.5:cor2}
Let $q\ge1$, and let $0<\rho'<1$ be a fraction for which \eqref{eq:S16b:necessary} fails, that is, $qA(\rho')<\floor{1/\rho'}+1$.
Then for every fixed $\rho<\rho'$, every list of at most $q$ partitions of $[d]$ with all block masses at most $\rho$ has density of free triples at least a positive constant that depends only on $q$, $\rho$ and $\rho'$.
\end{corollary}

\begin{proof}
By \cref{src:11.5:lem3} every list of at most $q$ partitions of a finite set with block masses at most $\rho'$ has a free triple.
Apply \cref{src:11.5:lem9} with $\xi=\rho'-\rho$.
\end{proof}

\begin{remark}\label{src:11.5:rem2}
No random sample is taken by the algorithm.
\Cref{src:11.3:lem1} constructs the three disjoint chunks deterministically from the count of free triples, by conditional expectations, in polynomial time.
The resulting fixed saving can be very small, but it is independent of $m$, $d$ and $N$.
\end{remark}

The fraction $\rho_7$ lies below one half.
The next example shows that for seven partitions the method stops before one half is reached.

\begin{example}\label{src:11.5:ex1}
For $d$ divisible by eight, label equally many groups by each vector of $\F_2^3$.
For each of the seven nonzero linear forms on that space use its two fibers as a partition.
All blocks have size $d/2$.
For any three positions with vector labels $x,y,z$, the two differences $y-x$ and $z-x$ span a space of dimension at most two.
A nonzero linear form annihilates their span, so those three positions lie in one block of its partition.
There is no free triple, and there are no three nonempty chunks of the form required in \cref{src:11.3:lem1}, since one group from each chunk would form a free triple.
Repeating the partitions gives the same barrier for any larger $q$.
This is a geometric obstruction to that contraction construction for blocks of half the groups.
It is not a lower bound on all contractions of seven products, and not a lower bound on MCZ.
\end{example}

\subsection{A rank bound for dense reencodings into a common matrix}
\label{sec:src:11.6}

The last three subsections of this section concern limits.
Each takes one natural plan for a mixed-cut zero test and shows how far the plan can go.
None of the results is a lower bound for MCZ itself.

The first plan is to reencode the coefficients into a common matrix.
Suppose all $N$ terms of an input factor along one cut $S\mid T$ of the groups.
Written as a matrix with rows indexed by the labels on $S$ and columns by the labels on $T$, the coefficient array then has rank at most $N$, and the rank tests of \cref{sec:src:10.5} decide whether it is zero at a cost governed by the input tables and by the rank bound times the longer side of the matrix.
When the terms factor along different cuts, a flattening need not have this property, because a product along one cut can have full rank along another.
\Cref{sec:src:10.4.4} showed, with the Walsh bipartitions as the example, that the rank accounting of a single cut of the groups, or of their bits, cannot give a fixed saving for all terms at once.
One can still hope to apply first a linear map $L$ from the coefficient space onto a space of $A\times B$ matrices, chosen so that every single product along every supplied cut is sent to a matrix of small rank $R$.
A sum of $N$ products is then sent to a matrix of rank at most $NR$.
We call such a map a reencoding into a common matrix.
The map may be dense: no sparsity, no product structure and no relation to the positions of the coefficients is assumed.

In this subsection we test the plan on the same Walsh bipartitions.
\Cref{src:11.6:thm3} and its corollary show that for an invertible $L$ and a growing family of Walsh cuts the product $BR$ of the rank bound and the longer side must be at least $m^{3d/4-o(d)}$, however dense $L$ is.
So the plan cannot save more than a quarter of the exponent $d$, and when the matrix is far from square it cannot save any fixed fraction.
A smaller saving with a nearly square matrix is not excluded.

\subsubsection{Intersections of compression spaces}\label{sec:src:11.6.1}

The rank bound rests on a statement about subspaces of the coefficient space in which no reencoding appears.
The tensors of rank at most $r$ across a cut do not form a linear space, but every linear space of such tensors lies in a linear space of a simple shape.
We bound the dimension of an intersection of spaces of this shape, one for each of many Walsh cuts.

Let $d=2^h\ge2$ and $m\ge2$, and index the $d$ groups by $\F_2^h$.
Let $k$ be a field, let $V_i=k^m$, let $V_S=\bigotimes_{i\in S}V_i$ for a set $S$ of groups, and let $V=V_{[d]}$.
For a nonzero $v\in\F_2^h$ and the Walsh character $\chi_v(i)=(-1)^{v\cdot i}$, write
\[
S_v=\{i:\ \chi_v(i)=+1\},\qquad T_v=S_v^{c} .
\]
The character takes each of its two values on half of the groups, so $S_v\mid T_v$ cuts the groups into two halves; we call it a Walsh half-cut.
Two different Walsh half-cuts cross evenly, each of the four intersections of their sides containing $d/4$ groups.
Fix any nonempty subfamily $\mathcal K$ of $K$ distinct such half-cuts.
We call its members the supplied cuts.
All tensor spaces in this subsection have the usual coordinate bases.
Define
\[
\Delta=6d/\sqrt K+3 .
\]

For a cut $S\mid T$ we view an element of $V=V_S\otimes V_T$ as a matrix with rows indexed by the coordinate tuples on $S$ and columns by those on $T$.
The rank of this matrix is the flattening rank of the tensor at the cut.
For subspaces $U\subseteq V_S$ and $Z\subseteq V_T$, the space $U\otimes V_T$ consists of the matrices whose columns lie in $U$, and $V_S\otimes Z$ of the matrices whose rows lie in $Z$.
We call the sum $U\otimes V_T+V_S\otimes Z$ the compression space of $U$ and $Z$.
In bases adapted to $U$ and $Z$ it consists of the matrices that vanish outside the rows belonging to $U$ and the columns belonging to $Z$.
The lemma bounds the dimension of an intersection of compression spaces, one for each supplied cut.

\begin{lemma}\label{src:11.6:lem1}
For each $v\in\mathcal K$, choose arbitrary subspaces $U_v\subset V_{S_v}$ and $Z_v\subset V_{T_v}$ of dimension at most $r$.
Over any field,
\begin{equation}\label{eq:S16b:walsh-intersection}
\dim\bigcap_{v\in\mathcal K}\bigl(U_v\otimes V_{T_v}+V_{S_v}\otimes Z_v\bigr)\le16\,r^2m^{2\Delta} .
\end{equation}
\end{lemma}

This is an intersection bound on arbitrary subspaces, not an inference about a single tensor from its individual ranks.

The proof has a linear part and a combinatorial part.
With respect to one fixed ordering of all coordinate tuples, every subspace of $V$ has a set of leading coordinates whose size is its dimension.
For a compression space this set is a union of two cylinders: the tuples whose part on $S_v$ lies in a set $P_v$ of at most $r$ patterns, together with the tuples whose part on $T_v$ lies in a set $Q_v$ of at most $r$ patterns.
The leading coordinates of the intersection lie in all these unions at once.
The combinatorial part bounds the size of a set $D$ of tuples with this property.
If $D$ is large, a uniformly random element of $D$ carries much information, and for a typical Walsh cut this information splits about evenly between the two sides.
But a tuple in one of the two cylinders has one side confined to at most $r$ patterns, which leaves that side with little information.
The comparison bounds $\abs D$.

Order the groups once and use the lexicographic order on their coordinate tuples.
For a nonzero vector the leading coordinate is the first tuple at which its entry is nonzero.
For a subspace the leading-coordinate set is its set of possible first nonzero coordinates, or equivalently the set of the distinct pivots of an echelon basis.
Its size equals its dimension by Gaussian elimination.
Restrict the same order of the groups to each side of every cut, so that leading coordinates are defined in the same way for subspaces of a side space $V_S$.

\begin{lemma}\label{src:11.6:lem2}
Let $S\mid T$ be a cut of the groups, and let $U\subseteq V_S$ and $Z\subseteq V_T$ be subspaces with leading-coordinate sets $P$ and $Q$.
Then the leading-coordinate set of the compression space $U\otimes V_T+V_S\otimes Z$ is
\begin{equation}\label{eq:S16b:leading-set}
\{x:\ x_S\in P\ \text{or}\ x_T\in Q\} .
\end{equation}
\end{lemma}

\begin{proof}
On a given side choose an echelon basis of the subspace, and extend it to a basis of the full side space having all distinct leading coordinates, by adjoining standard coordinate vectors at the missing pivots.
Consider the products of a vector of the extended basis on $S$ with a vector of the extended basis on $T$.
The leading tuple of a product is the merge of the two side leading tuples: any other tuple in its support is later in the full lexicographic order, including when the side indices interleave.
Indeed, let $x$ be another tuple in the support and look at the first group at which $x$ differs from the merge, say a group of $S$.
Then $x_S$ agrees with the leading tuple of the factor on $S$ at all earlier groups of $S$ and differs from it at this group.
Since $x_S$ lies in the support of that factor, it is later than the leading tuple, and so it is larger at this group.
The merges of the pairs of side leading tuples are distinct and exhaust the grid.
So the products of the two extended bases are an ambient basis on the full grid with all distinct leading coordinates.

The products with at least one factor from the original subspace bases span the compression space.
Because their leading coordinates are distinct, the leading coordinate of a nonzero combination of them is the earliest leading coordinate among the products that enter it.
Hence the leading-coordinate set of the compression space is the set of the leading coordinates of these products, which is \eqref{eq:S16b:leading-set}.
\end{proof}

The second lemma is the combinatorial bound.

\begin{lemma}\label{src:11.6:lem3}
Let $D$ be a set of coordinate tuples on the full grid.
Suppose that for every $v\in\mathcal K$ there are a set $P_v$ of tuples on $S_v$ and a set $Q_v$ of tuples on $T_v$, each with at most $r$ elements, such that every $x\in D$ satisfies $x_{S_v}\in P_v$ or $x_{T_v}\in Q_v$.
Then $\abs D\le16\,r^2m^{2\Delta}$.
\end{lemma}

\begin{proof}
If $D$ is empty the claim is immediate.
Otherwise choose $x$ uniformly in $D$, and write $D_0=\abs D$.
Let $p_i(x)$ be the conditional probability of the $i$th coordinate of $x$ given all preceding coordinates, and let $a_i(x)=-\log_mp_i(x)$.
The product of the $p_i(x)$ is the probability $1/D_0$ of $x$.
Then
\[
\sum_ia_i(x)=\log_mD_0,\qquad\mathbb{E}_x\,a_i(x)^2<9 .
\]
For completeness, the latter follows from the conditional tail estimate $\Pr(a_i>t)\le m^{1-t}$ for $t\ge1$, obtained by summing the probabilities of at most $m$ outcomes with conditional probability below $m^{-t}$.
Integrating $2t\Pr(a_i>t)$, with the trivial bound one for $t\le1$, gives
\[
\mathbb{E}_x\,a_i(x)^2\le1+\int_1^\infty2t\,m^{1-t}\,dt=1+2/\ln m+2/(\ln m)^2<9 .
\]

Next we compare the two sides of a random supplied cut.
For a real function $i\mapsto a_i$ on $\F_2^h$, orthogonality of the Walsh characters gives the Parseval identity $\sum_{v\in\F_2^h}\bigl(\sum_i\chi_v(i)a_i\bigr)^2=d\sum_ia_i^2$.
The sum over the supplied cuts is at most the sum over all $v$.
Hence Walsh Parseval and averaging over the supplied $K$ cuts imply
\[
\mathbb{E}_{x,v}\Bigl(\sum_i\chi_v(i)a_i(x)\Bigr)^2\le(d/K)\,\mathbb{E}_x\sum_ia_i^2<9d^2/K .
\]
The sum $\sum_i\chi_v(i)a_i(x)$ is the difference of the two side sums $\sum_{i\in S_v}a_i(x)$ and $\sum_{i\in T_v}a_i(x)$.
Thus, by Markov's inequality, with probability at least $15/16$ the absolute difference of the two side sums is at most $12d/\sqrt K$.
The side sums add up to $\log_mD_0$, so in particular each sum is then at least $(\log_mD_0)/2-6d/\sqrt K$.

Now we bound marginal probabilities.
For either fixed side $S$, form a second sequential distribution on the full grid, using conditional probabilities given just the preceding $S$ coordinates when the current index is in $S$, and the original probabilities given the full prefix on indices outside $S$.
At prefixes of probability zero use arbitrary normalized conditional probabilities.
The factors for the indices outside $S$ are the same in both distributions, and the conditional probabilities along $S$ multiply to the marginal probability of $x_S$.
So the likelihood ratio of the second distribution on the original support is
\[
\frac{\Pr(X_S=x_S)}{\prod_{i\in S}p_i(x)} .
\]
Its mean under the original distribution is at most one, since the second distribution has total mass one.
By Markov's inequality, with probability at least $1-m^{-3}\ge7/8$ the ratio is at most $m^3$.

Apply this to both sides of the random cut and use a union bound with the Walsh estimate.
With probability at least $1-1/16-1/8-1/8\ge1/2$ over $x$ and $v$, both side sums are at least $(\log_mD_0)/2-6d/\sqrt K$ and both ratios are at most $m^3$, and then for $S=S_v$ and for $S=T_v$
\[
\Pr(X_S=x_S)\le m^3\prod_{i\in S}p_i(x)=m^{3-\sum_{i\in S}a_i(x)}\le\frac{m^{3+6d/\sqrt K}}{\sqrt{D_0}}=\frac{m^{\Delta}}{\sqrt{D_0}} .
\]
There exists therefore a fixed cut for which at least half the labels in $D$ have both marginal probabilities at most $m^\Delta/\sqrt{D_0}$.
Call these labels good.

Each good label lies in one of the two cylinders $\{x_{S_v}\in P_v\}$ and $\{x_{T_v}\in Q_v\}$ for this cut.
Consider the patterns in $P_v$ that occur as the part on $S_v$ of a good label, and the patterns in $Q_v$ that occur as the part on $T_v$ of a good label.
There are at most $r$ of each kind, and each such pattern has total marginal probability at most $m^\Delta/\sqrt{D_0}$.
Consequently
\[
\frac12\le\Pr(x\text{ good})\le\frac{2rm^\Delta}{\sqrt{D_0}} .
\]
It follows that $D_0\le16\,r^2m^{2\Delta}$.
\end{proof}

\begin{proof}[Proof of \cref{src:11.6:lem1}]
Denote the leading-coordinate sets of $U_v$ and $Z_v$ by $P_v$ and $Q_v$; then $\abs{P_v},\abs{Q_v}\le r$.
By \cref{src:11.6:lem2} the leading-coordinate set of the summand space for $v$ is $\{x:\ x_{S_v}\in P_v\text{ or }x_{T_v}\in Q_v\}$.
The leading-coordinate set $D$ of the intersection is contained in this set for every cut, since every element of the intersection is in each summand space.
It remains only to bound the cardinality of this combinatorial intersection, which is done in \cref{src:11.6:lem3}, and the dimension of the intersection is $\abs D$.
This simultaneous use of one order of the groups is important.
Arbitrary unrelated choices of pivot coordinates for crossing cuts do not establish the containment.
\end{proof}

The first consequence concerns linear spaces of tensors of bounded rank.

\begin{corollary}\label{src:11.6:cor2}
If $k$ is infinite and $W\subset V$ is a linear space with flattening rank at most $r$ at every supplied cut for every element, then $\dim W\le16\,r^2m^{2\Delta}$.
The same proof applies to a linear space whose rank bound has been established over the algebraic closure of a finite field.
\end{corollary}

\begin{proof}
On each supplied cut pick a matrix $X$ of maximum rank $r_v\le r$ from $W$, and normalize its pivot block to $I_{r_v}$ by invertible row and column operations, so that $X=\diag(I_{r_v},0)$.
Write a matrix $Y$ in the corresponding block form, with blocks $Y_{11},Y_{12},Y_{21},Y_{22}$.
For any $Y\in W$, the lower right block of $Y$ in this normalization is zero.
To see this, consider $X+tY$, which lies in $W$ for every $t\in k$.
Its upper left block $I+tY_{11}$ is invertible for all but finitely many $t$, and for these $t$ the rank of $X+tY$ is $r_v$ plus the rank of the Schur complement
\[
tY_{22}-t^2\,Y_{21}(I+tY_{11})^{-1}Y_{12} .
\]
All these matrices have rank at most $r_v$, so the Schur complement vanishes for infinitely many $t$ and is identically zero.
The coefficient of the linear parameter $t$ in it is the block $Y_{22}$.

The matrices with vanishing lower right block form the compression space of the column space and the row space of $X$.
Thus $W$ lies in the compression space formed by the column and row spaces of $X$, which have dimension $r_v\le r$, and this holds at every supplied cut.
Apply \cref{src:11.6:lem1}.

If the base field is finite and the rank bound holds for all elements of the scalar extension of $W$ to the algebraic closure, apply the argument to this extension, which has the same dimension.
\end{proof}

The compression space of the column space and the row space of $X$ is the tangent space, at $X$, of the variety of matrices of rank at most the rank of $X$.
This gives a version of the corollary for varieties.

\begin{corollary}\label{src:11.6:cor3}
Over an algebraically closed field, the common locus of rank at most $r$ of the $K$ flattenings, that is, the set of tensors in $V$ whose flattening rank is at most $r$ at every supplied cut, has dimension at most $16\,r^2m^{2\Delta}$.
\end{corollary}

\begin{proof}
On each irreducible component choose a point simultaneously attaining its componentwise maximum ranks, that is, the largest rank that occurs on the component at each supplied cut.
Each maximum occurs on a nonempty open subset of the component, and the finite intersection of these subsets is nonempty.
The tangent space of the reduced component at this point is contained in the same linear compressions as in \cref{src:11.6:cor2}.
This is obtained by differentiating the minors of size one more than the maximum rank at a cut, which vanish on the whole component: in the normalization $\diag(I,0)$ of the chosen point, the differentials of these minors at the point are the coordinates of the lower right block.
The dimension of a component at a closed point is at most its Zariski tangent dimension.
This gives the same bound by \cref{src:11.6:lem1}, even when the componentwise maxima are smaller than $r$.
\end{proof}

\subsubsection{The rank budget of a dense reencoding}\label{sec:src:11.6.2}

We return to reencodings and keep the supplied Walsh cuts $\mathcal K$ and the number $\Delta$.
Let $L\colon V\to k^{A\times B}$ be any surjective linear map, with $1\le A\le B$ and with no hypothesis of sparsity, numerical conditioning, matching of supports, or factorization.
In the isomorphism case $AB=m^d$.
By a single product at a supplied cut $S\mid T$ we mean a tensor $u\otimes v$ with $u\in V_S$ and $v\in V_T$; these are the partition products with the two blocks $S$ and $T$.
In the rest of this subsection $v$ denotes such a vector and no longer indexes a Walsh character, and the supplied cuts are written $S\mid T$.
To distinguish them from the rows and columns of the output matrices, we call the cuts of the groups and the flattening ranks across them physical.
Let $R$ be the maximum ordinary output matrix rank of $L(F)$ over the single products $F$ with entries in the base field, across all supplied cuts.
Put $\nu=1$ for an infinite base field, and $\nu=\ceil{\log_q(A+1)}$ when $k=\F_q$.

For a matrix with sides $A\le B$, the cost of the rank tests of \cref{sec:src:10.5} is governed, apart from the size of the input tables, by the rank bound times $A+B-1$, which is the rank bound times the longer side up to a factor of two.
For this reason we measure a reencoding by the product $BR$, and we call it the common-cut rank budget.
A subdense test by this plan needs a budget of at most $m^{(1-\epsilon)d}$.
We call a reencoding with such a budget a common-cut certificate of budget $m^{(1-\epsilon)d}$, and we call it isomorphic when $L$ is an isomorphism.
The theorem bounds the budget from below.

\begin{theorem}\label{src:11.6:thm3}
Let $L\colon V\to k^{A\times B}$ be any surjective linear map with $1\le A\le B$, and let $R$ and $\nu$ be as above, for a family of $K$ supplied Walsh half-cuts and $\Delta=6d/\sqrt K+3$.
The common-cut rank budget satisfies
\begin{equation}\label{eq:S16b:rank-budget}
BR\ \ge\ \min\Bigl\{\frac{AB}{2K\nu^2},\ \frac{B^{3/2}}{12\,\nu^2m^{\Delta}}\Bigr\} .
\end{equation}
\end{theorem}

For isomorphisms the bound has the following asymptotic consequences.

\begin{corollary}\label{src:11.6:cor4}
\begin{enumerate}[label=(\roman*)]
\item For isomorphisms and any growing Walsh subfamily, $K\to\infty$, the bound \eqref{eq:S16b:rank-budget} gives $BR\ge m^{3d/4-o(d)}$, with arbitrary dense linear coefficient changes over every fixed finite field.
\item If the shorter output dimension is at most $m^{d/3+o(d)}$, then $BR\ge m^{d-o(d)}$ even for such arbitrary dense changes.
\item For a proposed fixed saving $\epsilon>0$ and the full growing library, that is, the family of all $d-1$ Walsh half-cuts, a necessary condition on any isomorphic common-cut certificate of budget $m^{(1-\epsilon)d}$ is
\[
\log_mA\ge(1/3+2\epsilon/3)\,d-o(d) .
\]
\end{enumerate}
\end{corollary}

\begin{proof}
In all three statements $AB=m^d$ and $A\le B$, so $B\ge m^{d/2}$.
Over a fixed finite field $\F_q$ we have $\nu\le\log_q(m^d+1)+1$, so $\nu^2=m^{o(d)}$; over an infinite field $\nu=1$.
There are $d-1$ Walsh half-cuts, so $K<d$, and $m^\Delta=m^{6d/\sqrt K+3}=m^{o(d)}$ when $K\to\infty$.
The first entry of the minimum in \eqref{eq:S16b:rank-budget} is therefore $m^{d-o(d)}$, and the second is $B^{3/2}m^{-o(d)}$.

(i) Use $B^{3/2}\ge m^{3d/4}$.

(ii) If $A\le m^{d/3+o(d)}$ then $B\ge m^{2d/3-o(d)}$ and $B^{3/2}\ge m^{d-o(d)}$.

(iii) If $BR\le m^{(1-\epsilon)d}$, the first entry of the minimum is too large for large $d$, so $B^{3/2}\le m^{(1-\epsilon)d+o(d)}$.
Then $\log_mB\le(2/3)(1-\epsilon)d+o(d)$, and $\log_mA=d-\log_mB$ gives the claim.
\end{proof}

\begin{remark}\label{src:11.6:rem1}
Thus no such method can save more than one quarter of the alphabet exponent, which is the exponent $d$ of $m$ in the size of the array.
Extreme output rectangles, those whose shorter side is at most $m^{d/3+o(d)}$, cannot give any fixed saving.
The balanced dense case with a smaller saving remains open.
The bound \eqref{eq:S16b:rank-budget} is not an unrestricted MCZ lower bound.
It is also weaker than the bounds of the form $m^{d-o(d)}$, which we call near-dense, that \cref{app:PI:neardense} proves for structured encodings.
\end{remark}

The idea of the proof of \cref{src:11.6:thm3} is to turn the hypothesis on $L$, which concerns the images of single products, into a linear space of tensors to which \cref{src:11.6:cor2} applies.
The tensors come from the dual map.
A linear form on the output matrices, composed with $L$, is a linear form on $V$, hence a tensor in the dual coordinate space.
Take the form $a\otimes b$, where $a$ vanishes on the column space and $b$ on the row space of a product image of the largest rank at a cut.
A second-order expansion of the rank condition shows that the resulting tensor has small flattening rank at that cut.
Forms $a$ and $b$ that serve all supplied cuts at once give a linear space of such tensors of dimension about $B$, and the corollary bounds this dimension.

Before the expansion, the base field is replaced by an algebraically closed field; no uncontrolled genericity assumption is needed for this.

\begin{lemma}\label{src:11.6:lem4}
Let $\widetilde R=\nu^2R$.
Over the algebraic closure of $k$, every single product at a supplied cut has output rank at most $\widetilde R$.
The linear map remains surjective under scalar extension.
\end{lemma}

\begin{proof}
For a finite field $k=\F_q$, extend scalars to its extension of degree $\nu$, which has more than $A$ elements.
Each product of two factors with values in the extension is a sum of at most $\nu^2$ products over the base field with scalar coefficients in the extension; to see this expand both factors in a field basis.
The output rank of such a product is at most $\nu^2R$ by subadditivity of the matrix rank.
If a product over the algebraic closure had greater rank, there would exist a minor of the output matrix, of size at most $A$, that is a nonzero polynomial in the coordinates of the two factor vectors, of degree at most $A$ in each variable.
A nonzero polynomial with every individual degree below the size of the extension cannot vanish on its entire Cartesian grid; this follows by repeated univariate interpolation.
That would give a product of rank greater than $\nu^2R$ in the extension of degree $\nu$, a contradiction.
For an infinite base field the same interpolation argument gives the bound over the algebraic closure without loss, with $\nu=1$.
We may therefore work over an infinite algebraically closed field with the uniform bound $\widetilde R=\nu^2R$.
Surjectivity is preserved because the rank of the matrix of $L$ does not change under scalar extension.
\end{proof}

From here on the field is algebraically closed.
Fix a supplied physical cut $S\mid T$, and temporarily regard $L(u\otimes v)$, for $u\in V_S$ and $v\in V_T$, as a bilinear matrix pencil.
Its maximum rank is $r_S\le\widetilde R$.
Choose $u_0,v_0$ attaining it, and normalize the output row and column bases until $L(u_0\otimes v_0)=\diag(I_{r_S},0)$.
Matrices are written in the corresponding block form, the block with index $11$ having size $r_S\times r_S$.

\begin{lemma}\label{src:11.6:lem5}
For any $u\in V_S$ and $v\in V_T$ write
\[
X=L(u\otimes v_0),\qquad Y=L(u_0\otimes v),\qquad Z=L(u\otimes v) .
\]
Then $X_{22}=Y_{22}=0$ and
\begin{equation}\label{eq:S16b:schur}
Z_{22}=X_{21}Y_{12}+Y_{21}X_{12} .
\end{equation}
\end{lemma}

\begin{proof}
Put $M_0=L(u_0\otimes v_0)$.
The matrix pencil
\[
M(t,s)=L\bigl((u_0+tu)\otimes(v_0+sv)\bigr)=M_0+tX+sY+tsZ
\]
has rank at most $r_S$ identically, because each of its values is the image of a single product at the cut; so all its minors of size $r_S+1$ vanish as polynomials in $t$ and $s$.
Its upper left block $I+tX_{11}+sY_{11}+tsZ_{11}$ is invertible as a formal power series at $(t,s)=(0,0)$.
The rank of $M(t,s)$ is $r_S$ plus the rank of its Schur complement, so the Schur complement
\[
M_{22}-M_{21}M_{11}^{-1}M_{12}
\]
is zero as a power series in $t$ and $s$.
Here $M_{22}=tX_{22}+sY_{22}+tsZ_{22}$, and $M_{21}$ and $M_{12}$ have no constant term, with linear terms $tX_{21}+sY_{21}$ and $tX_{12}+sY_{12}$.
The two linear coefficients of the Schur complement give $X_{22}=Y_{22}=0$.
The product $M_{21}M_{11}^{-1}M_{12}$ has $ts$ coefficient $X_{21}Y_{12}+Y_{21}X_{12}$, since the inverse contributes only its constant term $I$ in this degree.
Taking the $ts$ coefficient gives \eqref{eq:S16b:schur}.
\end{proof}

The formula \eqref{eq:S16b:schur} is free of the characteristic.
No division by two occurs, so it holds also in characteristic two.
Both cross terms must in general be retained; dropping one would incorrectly assume a fixed orientation of the pencil.

In the original bases let $A'_S\subset(k^A)^*$ and $B'_S\subset(k^B)^*$ be the annihilators of the column space and of the row space of the pivot matrix $M_0$.
They have codimension $r_S$.
For linear forms $a\in(k^A)^*$ and $b\in(k^B)^*$, the form $a\otimes b$ on the output matrices sends a matrix to its contraction with $a$ on the rows and $b$ on the columns.
The dual map $L^*$ sends $a\otimes b$ to its composition with $L$, a linear form on $V$.
Here the dual is a linear map into $V^*$, canonically identified with the coordinate tensor space by dual bases; it is not the inverse of $L$.
We call $L^*(a\otimes b)$ a dual coefficient tensor.

\begin{lemma}\label{src:11.6:lem6}
For every $a\in A'_S$ and $b\in B'_S$, the dual coefficient tensor $L^*(a\otimes b)$ has physical flattening rank at most $2r_S$ at $S\mid T$.
\end{lemma}

\begin{proof}
Pair \eqref{eq:S16b:schur} with $a\otimes b$.
In the normalized bases $a$ and $b$ are supported on the coordinates of the second block, so the value of $a\otimes b$ on $Z=L(u\otimes v)$ is the contraction of $Z_{22}$ with $a$ and $b$, which by \eqref{eq:S16b:schur} equals
\[
(aX_{21})(Y_{12}b)+(aY_{21})(X_{12}b) .
\]
Each of the two terms is a sum over the $r_S$ coordinates of the first block.
The entries of $aX_{21}$ and of $X_{12}b$ are linear functions of $u$, and the entries of $Y_{12}b$ and of $aY_{21}$ are linear functions of $v$.
The resulting bilinear form in $u,v$ is therefore the sum of $r_S$ products of a linear function in $u$ and one in $v$, plus $r_S$ products in the opposite orientation.
This bilinear form is the pairing of $L^*(a\otimes b)$ with $u\otimes v$.
Equivalently, the dual coefficient tensor $L^*(a\otimes b)$ has physical flattening rank at most $2r_S$ at $S\mid T$.
\end{proof}

\begin{proof}[Proof of \cref{src:11.6:thm3}]
By \cref{src:11.6:lem4} we work over an infinite algebraically closed field with $\widetilde R=\nu^2R$.
If $K\widetilde R\ge A/2$, the first branch of \eqref{eq:S16b:rank-budget} already follows upon multiplying $R\ge A/(2K\nu^2)$ by $B$.

Otherwise intersect all the annihilator spaces over the supplied cuts:
\[
A'=\bigcap_SA'_S,\qquad B'=\bigcap_SB'_S .
\]
Their dimensions are at least $A-K\widetilde R>A/2$ and $B-K\widetilde R\ge B/2$.
Choose a fixed nonzero $a\in A'$.
Since $L$ is surjective, its dual is injective, so
\[
W=L^*(a\otimes B')\subset V^*,\qquad\dim W=\dim B'\ge B/2 .
\]
By \cref{src:11.6:lem6} every element of this linear space has physical flattening rank at most $2\widetilde R$ at every supplied cut.
\Cref{src:11.6:cor2} implies
\[
B/2\le16\,(2\widetilde R)^2m^{2\Delta}=64\,\widetilde R^2m^{2\Delta} ,
\]
hence $\widetilde R\ge\sqrt B/(8\sqrt2\,m^\Delta)\ge\sqrt B/(12\,m^\Delta)$.
With $\widetilde R=\nu^2R$ and after multiplication by $B$ this is the second branch, and \eqref{eq:S16b:rank-budget} is proved.
\end{proof}

\begin{remark}\label{src:11.6:rem2}
The structural identities of this subsection were also checked on finite examples by exact computation.
The checks construct 105 arbitrary compression spaces at 31 intersections over several cuts, and compare their Gaussian pivots with the union of side pivot cylinders \eqref{eq:S16b:leading-set} in 9,450 ambient leading coordinates.
They also verify 512 instances of the second-order identity \eqref{eq:S16b:schur}, comprising 2,048 entries of Schur blocks, 128 dual flattening ranks, and the invertibility of 32 coefficient maps, including characteristic two.
The test maps include $X\mapsto X+PX^{\top}Q$ with nilpotent correction and invertible dense changes of bases on the two inputs and outputs; both product orientations are allowed.
These are finite checks of the structural identities.
They are not a numerical inference of the asymptotic bound of \cref{src:11.6:lem3}.
\end{remark}

\subsection{A dimension obstruction for columns with two nonzero entries}
\label{sec:src:11.7}\label{sec:src:11.7.1}

A zero test does not need an invertible encoding.
It is enough to have a linear map $L\colon k^M\to k^Q$, where $M=m^d$ is the number of coefficients, that is nonzero on every nonzero input of the class.
We call such a map a sketch, we say that it hits a tensor $F$ when $L(F)\ne0$, and we call $Q$ its output dimension.
The universal modulus of \cref{src:11.2:thm1} is a sketch of this kind.
The rank barriers of \cref{sec:src:11.6} and of \cref{sec:app:PI} primarily concern reversible coefficient encodings and a common output flattening.
Sketches that are not invertible, and only need to hit nonzero legal sums, can evade those hypotheses.
Here a legal product is a partition product over an admissible partition, and a legal sum is a sum of legal products.

The barrier of this subsection is different.
It concerns sparse columns of a general hitting map, and it needs neither reversibility nor a distinguished output matrix shape.
It is also independent of the binomial field extension of \cref{src:11.1:lem1}.
In the matrix of a sketch, the column of an input coordinate lists the output coordinates into which that coefficient enters.
We say that a column is supported on a set of rows when its nonzero entries lie in these rows, and we call a column two-supported when it is supported on at most two rows.
A sketch with such sparse columns would be cheap to apply.
We show that it needs an output dimension close to $M$, and that adding a dense matrix of low rank does not help.

Let $M=m^d$ be the input coefficient dimension.
A single coordinate tensor, with one nonzero entry, is one partition product over every admissible partition: take as factors the delta tables at the labels of the coordinate, that is, the tables with a single entry one, and scale one of them by the entry.
So any tensor supported on at most $N$ coordinates is a sum of at most $N$ legal products.
Even for just one allowed partition, a linear sketch for zero testing on the entire class of sums of $N$ products must therefore have no nonzero kernel vector supported on at most $N$ coordinates.
We express this by saying that the sketch hits every nonzero $N$-sparse tensor.

The first step finds a small set of linearly dependent columns in any matrix with two-supported columns and few rows.

\begin{lemma}\label{src:11.7:lem4}
Let $S$ be a $Q\times M_0$ matrix over any field with each column supported on at most two rows.
For an integer $r\ge1$, if
\[
Q<M_0^{r/(r+1)}/12 ,
\]
then some set of at most $4r+2$ columns is linearly dependent.
\end{lemma}

The proof reads the columns as the edges of a multigraph on the rows.
Columns whose edges form a connected subgraph with more edges than vertices are more vectors than the number of coordinates they involve, so they are dependent.
A graph with many more edges than vertices contains such a subgraph inside a small ball; otherwise the ball would be a tree up to one edge and would grow beyond the number of vertices.

\begin{proof}
A zero column, or two columns whose only nonzero entry lies in the same row, already give a dependence of size at most two.
Otherwise at most $Q$ columns have a single nonzero entry.
Represent each remaining column, which is two-supported, by an undirected edge between its two distinct support rows; keep parallel edges as distinct columns.
The resulting multigraph on $Q$ vertices has $M_2\ge M_0-Q\ge M_0/2$ edges.
Repeatedly delete vertices of degree less than $D=\floor{M_2/Q}$.
A nonempty subgraph of minimum degree at least $D$ remains, since completely deleting the graph would remove fewer than $DQ\le M_2$ edges.
Our assumed upper bound on $Q$ ensures $M_0/Q>12$, so
\[
D-2\ge M_0/(2Q)-3\ge M_0/(4Q)>0 .
\]

Take a breadth-first tree of radius $r$ in this surviving multigraph, from any vertex.
Suppose that the induced ball of radius $r$ contains two distinct edges outside the tree, which we call non-tree edges.
Join their four endpoints to the tree root along tree paths.
The union of these paths is a connected tree using at most $4r$ edges.
Adding the two non-tree edges gives a connected subgraph with more edges than vertices and at most $4r+2$ edges.
All associated columns of $S$ are supported on its vertex set.
They are more vectors than the dimension of the space of vectors supported there, hence linearly dependent, regardless of their nonzero field values.

Otherwise the ball has at most one non-tree edge.
Every vertex at depth strictly below $r$ has all its neighbors inside the ball, and it loses at most one parent edge and one non-tree incident edge from its possible children.
It therefore has at least $D-2$ tree children.
The ball of radius $r$ then contains at least $(D-2)^r$ vertices.
This would imply
\[
Q\ge\bigl(M_0/(4Q)\bigr)^r,\qquad Q\ge(M_0/4)^{r/(r+1)} ,
\]
contradicting the hypothesis.

Parallel edges cause no issue, because extra edges are counted with multiplicity.
A cycle of two edges need not on its own produce a linear dependence, which is why the argument uses two non-tree edges and strict edge excess.
\end{proof}

The theorem applies the lemma repeatedly to produce a sparse vector in the kernel of the sketch.
It allows a dense correction of low rank and arbitrary further columns.

\begin{theorem}\label{src:11.7:thm5}
Suppose a linear sketch $L\colon k^M\to k^Q$ writes $L=S+D$, where $D$ has ordinary linear rank at most $s$, and at least $M_0$ input columns of $S$ are supported on at most two output rows; the other columns can be arbitrary.
If $L$ hits every nonzero $N$-sparse tensor and an integer $r\ge1$ satisfies
\[
(s+1)(4r+2)\le\min\bigl(N,\floor{M_0/2}\bigr) ,
\]
then
\begin{equation}\label{eq:S16b:two-sparse-bound}
Q\ge(M_0/2)^{r/(r+1)}/12 .
\end{equation}
\end{theorem}

\begin{proof}
If \eqref{eq:S16b:two-sparse-bound} fails, consider only the $M_0$ two-supported columns.
Use \cref{src:11.7:lem4} greedily $s+1$ times, deleting the columns of each dependent set before the next step.
At every step at least $M_0/2$ columns remain, by the assumption $(s+1)(4r+2)\le\floor{M_0/2}$.
So the same strict dimension inequality, now $Q<(M_0/2)^{r/(r+1)}/12$, gives another dependent set of at most $4r+2$ columns.
Choose a nonzero kernel vector of $S$ on each dependent set and extend it by zeros on all other input coordinates.
These $s+1$ vectors are linearly independent because their supports are disjoint.
Their span has a nonzero vector in $\ker D$, by rank-nullity, since $D$ has rank at most $s$.
This vector is also in $\ker S$, and it is supported on at most $(s+1)(4r+2)\le N$ coordinates.
This contradicts the stated hitting property.
\end{proof}

With $r$ growing, the bound approaches the full dimension.

\begin{corollary}\label{src:11.7:cor1}
If $M_0=Mm^{-o(d)}$, which includes the case in which every column is two-supported, and $\min(N,M_0/2)/(s+1)\to\infty$, then \cref{src:11.7:thm5} forces $Q\ge m^{d-o(d)}$.
\end{corollary}

\begin{proof}
Take $r$ to grow with the ratio in the theorem: let $r$ be the largest integer with $(s+1)(4r+2)\le\min(N,\floor{M_0/2})$, so that $r\to\infty$.
By \eqref{eq:S16b:two-sparse-bound} and $M_0\le m^d$,
\[
Q\ge\frac{(M_0/2)^{1-1/(r+1)}}{12}\ge\frac{M_0}{24}\,m^{-d/(r+1)}=m^{d-o(d)} .
\]
This is the near-dense exponent.
\end{proof}

\begin{remark}\label{src:11.7:rem1}
The bound applies to noninjective sketches on the original coefficient space, including the critical regime in which $N$ grows but is much smaller than $m^{d/2}$.
A dense correction of ordinary low rank does not help when its rank is $o(N)$ and the indicated condition on $M_0$ holds.
For a composition of linear maps, the theorem also bounds the first intermediate dimension if that initial map has the stated structure, since subsequent maps cannot undo its sparse kernel.
\end{remark}

\begin{remark}\label{src:11.7:rem2}
The proof works over arbitrary fields and does not presume positivity of any contraction form.
It does not cover columns supported on three or more coordinates in general, nor dense sketches without such a decomposition into a sparse part and a part of low rank, nor an unrestricted MCZ algorithm using certificates that are not linear.
It is a barrier to a concrete class of noninvertible encodings that are linear in the coefficients, not a lower bound on MCZ itself.
\end{remark}

\begin{remark}\label{src:11.7:rem3}
The combinatorial steps were also checked by exact computation on finite examples.
The checks construct subgraphs with more edges than vertices, including multigraphs, verify 540 cases of growth of a ball that contains at most one cycle and 188 subgraphs with excess edges, and independently compute the nullspaces of the selected columns over finite fields.
For 64 arbitrary dense corrections of ordinary low rank in characteristics 2, 3, 5 and 7 they build the disjoint dependent sets, find a nonzero vector in the joint kernel, and verify the promised sparse support and the cancellation of the output.
In all, 1,208 dependent columns were checked.
These are supplemental finite checks, not probabilistic assumptions about edge weights.
\end{remark}

\subsection{Sparse sketches of higher locality}
\label{sec:src:11.8}\label{sec:src:11.8.1}

\Cref{src:11.7:thm5} is a near-dense dimension obstruction to sketches with at most two nonzero entries per input column, even with a limited dense correction.
One may ask whether the obstruction persists when two is replaced by three, or by any fixed number.
It does not.
We call the largest number of nonzero entries in a column of a sketch its column locality.
The theorem below shows that a suitable larger constant locality is categorically different.
Every small finite class of tensors, even one that mixes every scope partition, has a sketch of constant locality $\ell$ whose output dimension is of order $\ell D(pM)^{2/\ell}$, where $p^D$ bounds the size of the class and $M$ is the number of coefficients.
The sketch is obtained by a random choice, so this is a statement of existence and gives no algorithm.
For comparison, the subsection ends with a counting lower bound that holds for every locality.

\begin{theorem}\label{src:11.8:thm2}
Suppose $\mathcal A\subseteq\F_p^M$ has at most $p^D$ elements, with integers $D,M\ge1$.
\begin{enumerate}[label=(\roman*)]
\item For any integer $\ell\ge\ceil{16(1+\ln p)}$, there exists a linear sketch hitting every nonzero $F\in\mathcal A$, with at most $\ell$ nonzero entries per input column and output dimension at most
\begin{equation}\label{eq:S16b:sketch-dim}
\min\bigl\{M,\ \ceil{4e\ell D(pM)^{2/\ell}}\bigr\} .
\end{equation}
\item There also exists such a sketch of output dimension at most $\min\{M,\ceil{64e(1+\ln p)D}\}$ and column locality at most $\ceil{4\ln(4pM)}$.
\end{enumerate}
\end{theorem}

The theorem applies to any class $\mathcal A$, and we now state what it gives for mixed-cut sums.
Recall from \cref{sec:src:11.2} the class $\mathcal C_{N,h}\subseteq\F_p^M$, $M=m^d$, of all sums of at most $N$ products over arbitrary partitions of $[d]$ with every block of size at most $h$.
The count given there is $\abs{\mathcal C_{N,h}}\le p^D$ with
\begin{equation}\label{eq:S16b:class-count}
H=qm^h+\mathbf{1}_{r>0}m^r,\qquad D=N\bigl(H+\ceil{d\log_p(d+1)}\bigr),
\end{equation}
where $d=qh+r$ and $0\le r<h$.
The same subsection shows that every $\F_p$-linear sketch that hits all nonzero members of this class has output dimension at least $m^h\min(N,m^{d-h})$.

\begin{corollary}\label{src:11.8:cor1}
\begin{enumerate}[label=(\roman*)]
\item For the unrestricted mixed-cut class $\mathcal C_{N,h}$, \cref{src:11.8:thm2} applies with the value of $D$ in \eqref{eq:S16b:class-count}.
\item If $D\le M^{1-\eta}$ for a fixed $\eta>0$, a constant locality depending only on $p$ and $\eta$ gives $Q=O_{p,\eta}(M^{1-\eta/2})$, by taking $\ell\ge4/\eta$.
\item The version with logarithmic locality has the optimal order in the size of the parameters, up to constants, for the regime of large scopes in the lower bound $m^h\min(N,m^{d-h})$.
\end{enumerate}
Neither bound presupposes invertibility.
\end{corollary}

\begin{proof}
(i) This is the count \eqref{eq:S16b:class-count}.

(ii) Take $\ell\ge\max(4/\eta,\ceil{16(1+\ln p)})$.
Then $2/\ell\le\eta/2$, and \eqref{eq:S16b:sketch-dim} is at most $4e\ell\,p^{2/\ell}M^{1-\eta}M^{2/\ell}+1=O_{p,\eta}(M^{1-\eta/2})$.

(iii) The output dimension $\ceil{64e(1+\ln p)D}$ is linear in $D$.
In the regime in which $h$ is a fixed positive fraction of $d$ and $N\le m^{d-h}$, \cref{sec:src:11.2} observes that the lower bound $m^h\min(N,m^{d-h})$ nearly matches $D$.
\end{proof}

The proof of \cref{src:11.8:thm2} draws the sketch at random and bounds the probability that it misses a given vector.
The image of a vector with $s$ nonzero coordinates is a random walk of $\ell s$ steps on $\F_p^Q$, and the sketch misses the vector when the walk returns to zero.
For short walks the return probability is bounded by counting occupied coordinates, and this bound is small enough to pay for all vectors of small support in the ambient space.
For long walks a Fourier computation gives a bound that decays exponentially in $\min(\ell s,Q)$, which is small enough to pay for the at most $p^D$ members of the class.

Take a sketch into $\F_p^Q$ by drawing each column as the sum of $\ell$ independent uniform nonzero weighted coordinate vectors, which we call steps: choose $j\in[Q]$ and $c\in\F_p^\times$ independently and uniformly, and take $ce_j$.
Repetitions can only reduce the column support, so every column has at most $\ell$ nonzero entries.
For a fixed input vector of support size $s\ge1$, multiplying a column by its corresponding nonzero coefficient preserves the step distribution.
Thus its image is the sum of $k=\ell s$ independent steps.
Let $P_0(k)$ denote the probability that a sum of $k$ independent steps is zero, the return probability.

\begin{lemma}\label{src:11.8:lem1}
If $2\le k\le Q$, then with $t=\floor{k/2}$,
\begin{equation}\label{eq:S16b:return-small}
\Pr[\text{return to zero}]\le\binom Qt(t/Q)^k\le\bigl(ek/(2Q)\bigr)^{k/2} .
\end{equation}
For $k=1$ the return probability is zero.
\end{lemma}

\begin{proof}
Call the $Q$ coordinates bins, and say that a step $ce_j$ falls into the bin $j$.
A zero sum has no bin containing exactly one step, since a single nonzero multiple of $e_j$ is not cancelled.
So there are at most $t=\floor{k/2}$ occupied bins, and all $k$ steps fall into some set of $t$ bins.
For a fixed set of $t$ bins this has probability $(t/Q)^k$.
Taking the union over all $t$-subsets of bins gives the first inequality.
The second follows from
\[
\binom Qt(t/Q)^k\le(eQ/t)^t(t/Q)^k=e^t(t/Q)^{k-t} ,
\]
together with $t\le k/2$ and $k/(2Q)\le1$: the base $t/Q$ is at most $k/(2Q)\le1$ and the exponent $k-t$ is at least $k/2$.
For $k=1$ the single step is nonzero.
\end{proof}

A second bound works for arbitrary $k\ge1$.
It starts from an identity.

\begin{lemma}\label{src:11.8:lem2}
For every $k\ge1$,
\begin{equation}\label{eq:S16b:fourier}
P_0(k)=p^{-Q}\sum_{w=0}^{Q}\binom Qw(p-1)^w\Bigl(1-\frac{pw}{(p-1)Q}\Bigr)^k .
\end{equation}
\end{lemma}

\begin{proof}
The characters of $\F_p^Q$ are $x\mapsto\exp(2\pi i(y\cdot x)/p)$, with $y\in\F_p^Q$.
For a character indexed by a vector $y$ of support weight $w$, the Fourier eigenvalue of one step, which is the expectation of the character on one step, equals $1-pw/((p-1)Q)$.
Indeed the step falls into a bin outside the support of $y$ with probability $1-w/Q$, where the character is one, and into a bin of the support with probability $w/Q$, where the average of a nontrivial character over nonzero scalars is $-1/(p-1)$.
The expectation of the character on the sum of $k$ independent steps is the $k$th power of this eigenvalue.
Character orthogonality expresses the probability of the value zero as the average of these expectations over all $y$, and there are $\binom Qw(p-1)^w$ vectors $y$ of weight $w$.
\end{proof}

From the identity we obtain a bound that decays exponentially.

\begin{lemma}\label{src:11.8:lem3}
For every $k\ge1$,
\begin{equation}\label{eq:S16b:return-any}
P_0(k)\le2\exp\bigl(-\min(k,Q)/4\bigr) .
\end{equation}
\end{lemma}

\begin{proof}
For $p=2$, the eigenvalues in \eqref{eq:S16b:fourier} are $1-2w/Q$, and $\abs{1-2w/Q}\le\exp(-2\min(w,Q-w)/Q)$.
With the symmetry of the binomial coefficients under $w\mapsto Q-w$ this gives
\[
P_0(k)\le2\bigl((1+e^{-2k/Q})/2\bigr)^Q .
\]
For $p>2$, set $a=p/(p-1)$.
On the portion with positive eigenvalue use $(1-aw/Q)^k\le e^{-akw/Q}$; the absolute values of the negative eigenvalues are at most $1/(p-1)\le1/2$.
It follows that
\[
P_0(k)\le\bigl((1+(p-1)e^{-ak/Q})/p\bigr)^Q+2^{-k} .
\]
Apply $1-x\le e^{-x}$ and the concavity bound $1-e^{-az}\ge(1-e^{-a})\min(z,1)$ with $z=k/Q$.
The first terms become $\exp(-\kappa\min(k,Q))$, and the coefficient $\kappa$ of $\min(k,Q)$ in the exponent is at least $1/4$ in each case.
For $p=2$ it is $(1-e^{-2})/2$, and for $p\ge3$ it is $(p-1)(1-e^{-p/(p-1)})/p\ge2(1-e^{-1})/3$.
The negative part $2^{-k}$ has rate $\ln2>1/4$.
Therefore \eqref{eq:S16b:return-any} holds.
\end{proof}

The factor two in \eqref{eq:S16b:return-any} accounts for the possible periodicity at $p=2$.
No assumption of independent uniform rows was made.

\begin{proof}[Proof of \cref{src:11.8:thm2}]
(i) Take $Q=\ceil{4e\ell D(pM)^{2/\ell}}$, unless it exceeds $M$, in which case the identity works.
For $1\le s\le D$ there are at most $(pM)^s$ vectors of that support size in the entire ambient space, and $k=\ell s\le Q$.
By \eqref{eq:S16b:return-small} their total failure probability is bounded by
\[
\sum_{s=1}^{D}\Bigl((pM)\bigl(e\ell D/(2Q)\bigr)^{\ell/2}\Bigr)^{s}\le\sum_{s\ge1}(1/8)^s=1/7 .
\]
Here we used $e\ell s/(2Q)\le e\ell D/(2Q)\le(pM)^{-2/\ell}/8$, so that each bracket is at most $8^{-\ell/2}\le1/8$.
For $s>D$ we have $\min(k,Q)\ge\ell D$.
There are only $p^D$ members of the prescribed class, and by \eqref{eq:S16b:return-any} their total failure probability is at most $2\exp(D\ln p-\ell D/4)<1/4$, because $\ell/4\ge4(1+\ln p)$.
The union bound is less than one.
This proves the existence of a single sketch hitting the whole class.

(ii) For the version with logarithmic locality take $\ell=\ceil{4\ln(4pM)}$ and $Q=\ceil{64e(1+\ln p)D}$, or the identity if $Q\ge M$.
For vectors whose $k=\ell s\le Q/(4e)$, the bound \eqref{eq:S16b:return-small} is at most $8^{-k/2}$ and gives a failure union bound of at most
\[
\sum_{s\ge1}\bigl((pM)\,8^{-\ell/2}\bigr)^s<1/3 .
\]
For the remaining vectors $\min(k,Q)>Q/(4e)$, so \eqref{eq:S16b:return-any} and the class count give a total of at most $2p^De^{-Q/(16e)}<1/4$.
Again a positive probability of a universal sketch remains.
\end{proof}

\begin{remark}\label{src:11.8:rem1}
These sketches are nonuniform: they are shown to exist and are not constructed, and in the proof they are stored by potentially $M\ell$ nonzero locations and weights.
Even a sketch of this shape that saves dimension need not be evaluable on an implicit product tensor without enumerating the input columns.
\Cref{src:11.8:thm2} shows specifically that the near-dense dimension obstruction of \cref{src:11.7:thm5} for two-supported columns cannot be extended just by replacing two by every fixed constant.
Additional structure, or a new argument for evaluation or constructibility, is required for a uniform MCZ algorithm.
In particular \cref{src:11.8:thm2} does not contradict the obstruction for two-supported columns: its locality is at least $\ceil{16(1+\ln2)}=28$.
\end{remark}

For comparison we give a lower bound on the output dimension that holds for every locality and allows a dense correction.

\begin{proposition}\label{src:11.8:prop1}
Let $L=S+A$ be a linear map into $k^Q$ over any field, with $\rank A\le c$, and suppose that $M_0$ columns of $S$ are each supported on at most $\ell$ rows.
Suppose $L$ hits every nonzero vector of support at most $N$.
Fix an integer $\ell\le r\le Q$ with $r+c<N$.
Then
\begin{equation}\label{eq:S16b:locality-bound}
M_0\,\frac{\binom r\ell}{\binom Q\ell}\le r+c,\qquad
Q\ge(r-\ell+1)\Bigl(\frac{M_0}{r+c}\Bigr)^{1/\ell} .
\end{equation}
\end{proposition}

\begin{proof}
For any $r$-subset of rows, there are at most $r+c$ of these columns with support wholly in that subset.
Otherwise choose $r+c+1$ such columns.
Their images under $S$ lie in a space of dimension $r$ and $A$ has rank at most $c$, so their $L$-rank is at most $r+c$.
A nonzero combination of them is then a kernel vector of $L$ of support at most $r+c+1\le N$, which is forbidden.

Now average uniformly over the $r$-subsets of rows.
Each column is included, in the sense that its support lies in the subset, with probability at least $\binom r\ell/\binom Q\ell$; a smaller support only increases inclusion.
Hence the expected number of included columns is at least $M_0\binom r\ell/\binom Q\ell$, and it is at most $r+c$.
This is the first inequality.
For the second, $\binom Q\ell/\binom r\ell=\prod_{i=0}^{\ell-1}(Q-i)/(r-i)$, and each factor is at most $Q/(r-\ell+1)$.
So $(Q/(r-\ell+1))^\ell\ge M_0/(r+c)$.
\end{proof}

\begin{remark}\label{src:11.8:rem2}
The bound \eqref{eq:S16b:locality-bound} holds over any field.
In the mixed-cut setting the premise on sparse vectors is automatic for any nonempty family of admissible partitions, by using $N$ delta products as in \cref{sec:src:11.7}.
The bound is useful for general $\ell$.
In the critical regime $\ell=2$ it is weaker than the graph argument of \cref{src:11.7:lem4}, which exploits small dependent sets of columns beyond a single row subset.
\end{remark}

\begin{remark}\label{src:11.8:rem3}
The identities and inequalities of this subsection were also checked by exact computation on finite examples.
The checks count all walks by dynamic programming and compare 160 rational return probabilities with the Fourier formula \eqref{eq:S16b:fourier}.
They check 423 instances of the occupancy bound without singleton bins of \cref{src:11.8:lem1}, by integer dynamic programming bin by bin.
They verify 530 rank dependencies exposed by the pigeonhole over row subsets of \cref{src:11.8:prop1}, with dense corrections of low rank, over characteristics 2, 3, 5 and 7.
These are independent checks of the combinatorial and spectral identities.
The asymptotic existence conclusions follow from the symbolic inequalities.
\end{remark}

\section{Reachable states, graded components and integer repairs}\label{sec:src:12}

\Cref{sec:src:8,sec:src:9,sec:src:10,sec:src:11} study one kind of input, a sum of products of tables whose partitions of the groups disagree.
They ask when such a sum vanishes modulo $M$ and how to divide it by $M$ when it does.
This last section of the part collects three further kinds of algorithm for coefficient arrays over a field or modulo $M$.
None of them reduces to a zero test across a cut that all the terms share.

Firstly, \cref{sec:src:12.2} treats an ordinary polynomial $F=P(g_1,\dots,g_v)$, in which an outer circuit $P$ is applied to forms $g_\ell$ of small degree.
We decide whether $F$ is zero over a field or modulo $M$, and in the modular case we build a circuit for the quotient $F/M$.
The algorithm reads the variables one at a time and follows what remains of $F$, written through Hasse derivatives of the forms and stored as a vector that we call a state.
Its cost is governed by the number of states that a run reaches.
Over $\Z/M\Z$ these states generate a module that need not be free, and \cref{sec:src:12.1} supplies the linear algebra that replaces a basis by a list of generating rows.

Secondly, \cref{sec:src:12.3} splits a polynomial into graded components.
Every variable carries a vector of integers, a monomial carries the sum of the vectors of its variables, called its profile, and we want a circuit for each component of constant profile.
We obtain it without divisions by hashing the profiles into a cyclic group, at a cost that depends on the number of profiles that occur.
When too many occur, \cref{loc:S17:energy} finds those that carry a prescribed share of the squared norm of the coefficient array and outputs their components approximately, with the help of the norm computations of \cref{sec:src:5,sec:src:11}.

Thirdly, \cref{sec:src:12.4,loc:S17:repair,loc:S17:hard} concern a certificate for a single nonlinear identity modulo $M$, which says that the coefficientwise product of two arrays vanishes.
Each array is a combination of the terms of a fixed list of partition products.
The certificate consists of integer lifts of the two combinations whose product vanishes over the integers, where a sum of squares can verify it.
We show how to search for the lift of one side, that lifts of both sides can be taken small whenever they exist, and that deciding whether they exist is $\NP$-complete.

We give the central proofs of all these results.
Where a proof below leaves out a computation or a case, the complete argument is given in \cref{sec:app:PJ:operators}, together with further quantitative examples.

\subsection{Generating rows over a composite modulus}\label{sec:src:12.1}

Over a field, a set of vectors that spans a space can be thinned to a basis.
Over $\Z/M\Z$ with $M$ composite this is no longer so, because a submodule of a free module need not be free.
For example, the single row of the $1\times 1$ matrix $(2)$ over $\Z/4\Z$ generates the module $\{0,2\}$, which has two elements and therefore no basis.
The constructions of the next subsections do not need a basis.
They need a list of rows of the given matrix that generate all its rows, together with the coefficients that express every row through the listed ones.
It matters that the listed rows are rows of the matrix itself.
Later a row is the coefficient vector of a Hasse derivative of a given form, or a state that the algorithm has reached, and a combination of such rows would no longer be an object of that kind.
The following lemma finds such a list at about the cost of a matrix multiplication.

For a matrix $A$ and a set $I$ of row indices we write $A[I,{:}]$ for the submatrix formed by the rows in $I$.
We set $\omega_0=\log_2 7$.
This is the exponent of Strassen's matrix multiplication \cite{Str69}, which uses no division and therefore works over every commutative ring.

\begin{lemma}\label{src:12.1}
Let $A$ be an $a\times b$ matrix over a field or over $\Z/M\Z$ with $M\ge 2$.
One can deterministically find a set $I$ of row indices of $A$ and an explicit coordinate matrix $C$ with
\[
A=C\,A[I,{:}].
\]
Over a field the rows in $I$ can be chosen independent, so that $\abs{I}\le b$.
Over $\Z/M\Z$ one has $\abs{I}\le\min(a,\,b\log_2 M)$.
The cost is
\[
O\bigl(\max(a,b)\,\min(a,b)^{\omega_0-1}\,\poly(L,\log(a+b+2))\bigr),
\]
where $L=1+\ceil{\log_2 M}$, and $L$ is omitted over a field.
No factorization of $M$ is required.
Zero rows are never selected.
\end{lemma}

\begin{proof}
The proof is a recursion on the columns.
We solve the problem for the left half of the columns, remove from the right half what the selected rows already account for, solve the problem for what is left, and combine the two answers.
Over a field this is Gaussian elimination, arranged so that the work is done by matrix products.
Over $\Z/M\Z$ a nonzero entry need not be invertible.
When this blocks the elimination, one of two things happens.
Either we meet a factorization of $M$ into two coprime factors without having looked for one, and we treat the two factors separately.
Or all remaining entries have a common factor with $M$, and we divide them by it and continue modulo a smaller number.

Suppose that the entries lie in a field.
If $A$ has one column and this column is zero, we select no row and $C$ is the empty $a\times 0$ matrix.
If the column is not zero, we select one row $i$ with $A[i]\neq 0$ and put $C[r]=A[r]/A[i]$ for every row $r$.
If $A$ has more than one column, we split the columns into a left half $A_L$ and a right half $A_R$.
Recursively we find independent rows $I$ of $A_L$ and coordinates $C$ with $A_L=C\,A_L[I,{:}]$.
The same combinations of the rows $I$ need not reproduce the right half, and we subtract $C\,A_R[I,{:}]$ from it to form its residual
\[
A_R'=A_R-C\,A_R[I,{:}].
\]
Recursively again we find independent rows $J$ of $A_R'$ and coordinates $E$ with $A_R'=E\,A_R'[J,{:}]$.
Since the rows $I$ of $A_L$ are independent, a row in $I$ has only one expression through them.
So $C[I,{:}]$ is the identity matrix and the rows $I$ are zero in the residual.
Zero rows are never selected, hence $I$ and $J$ are disjoint.
The full coordinates on the rows $I\cup J$ of $A$ are
\[
\bigl[\,C-E\,C[J,{:}],\ \ E\,\bigr],
\]
where the first block of columns belongs to the rows $I$ and the second block to the rows $J$.
We check this on the two halves.
On the left half we use $C[J,{:}]\,A_L[I,{:}]=A_L[J,{:}]$ and get
\[
\bigl(C-E\,C[J,{:}]\bigr)A_L[I,{:}]+E\,A_L[J,{:}]
=A_L-E\,A_L[J,{:}]+E\,A_L[J,{:}]=A_L .
\]
On the right half we use $A_R'[J,{:}]=A_R[J,{:}]-C[J,{:}]\,A_R[I,{:}]$ and get
\[
\bigl(C-E\,C[J,{:}]\bigr)A_R[I,{:}]+E\,A_R[J,{:}]
=C\,A_R[I,{:}]+E\,A_R'[J,{:}]=C\,A_R[I,{:}]+A_R'=A_R .
\]
Restriction first to the left half and then to the right residual proves that the rows $I\cup J$ of $A$ are independent.
Indeed, let a combination of them with coefficient vectors $\lambda$ on $I$ and $\mu$ on $J$ vanish.
Restricted to the left half it reads $\bigl(\lambda^{T}+\mu^{T}C[J,{:}]\bigr)A_L[I,{:}]=0$, so $\lambda^{T}=-\mu^{T}C[J,{:}]$ by the independence of the rows $I$ of $A_L$.
Restricted to the right half it then reads $\mu^{T}A_R'[J,{:}]=0$, so $\mu=0$ by the independence of the rows $J$ of $A_R'$, and then $\lambda=0$.
Independent rows of a matrix with $b$ columns number at most $b$.
A zero row of $A$ is a zero row of $A_L$, has zero coordinates there, and is therefore a zero row of $A_R'$ as well, so by induction it is not selected.

The cost over a field is that of the matrix products $C\,A_R[I,{:}]$ and $E\,C[J,{:}]$.
In a subproblem with $a$ rows and $w$ columns the selected sets have at most $\min(a,w)$ elements.
We cut the factors into square blocks of side $\min(a,w)$ and multiply the blocks by Strassen's algorithm, at a cost of $O(\max(a,w)\min(a,w)^{\omega_0-1})$ operations.
Suppose $a\ge b$.
At depth $k$ of the recursion there are $2^k$ subproblems of width $b/2^k$, and their total cost is $O(a\,b^{\omega_0-1})$ times $2^{k(2-\omega_0)}$.
The ratio $2^{2-\omega_0}$ is less than one, so the sum over all depths is $O(a\,b^{\omega_0-1})$.
Suppose $a<b$.
As long as the width is at least $a$, each level of the recursion costs $O(b\,a^{\omega_0-1})$ in total, and there are at most $1+\log(b/a)$ such levels.
Below them the subproblems have width at most $a$, and the estimate of the first case applies to each of them.

Suppose now that the entries lie in $\Z/M\Z$.
We run the same recursion but use an entry as a pivot only if it is a unit.
We call one run of this recursion a pass.
A pass may stop early and report a factorization of $M$ into two coprime factors, as described below.
Otherwise it returns a set $I$ and a matrix $C$ with two properties.
Firstly, the matrix $C[I,{:}]$ is the identity.
Secondly, every entry of the residual $B=A-C\,A[I,{:}]$ lies in the Jacobson radical $J(M)$, the ideal of residues that are divisible by every prime factor of $M$.
By the first property the rows $I$ of $B$ are zero.

Consider a matrix with one column.
For each nonzero entry $z$ we compute
\[
g_z=\gcd(M,\ z^{L}\bmod M).
\]
Every prime power $p^{e}$ that divides $M$ satisfies $2^{e}\le M<2^{L}$, so $L$ is at least every exponent in the factorization of $M$.
Hence $z^{L}$ is divisible by the full power of each prime of $M$ that divides $z$, and by no other prime of $M$.
So $g_z$ is the product of the full prime powers of $M$ at the primes that divide $z$.
If $g_z=1$ for some entry, this entry is a unit.
We select its row $i$ and put $C[r]=A[r]\,A[i]^{-1}$; then $C[i]=1$ and the residual is zero.
If no entry is a unit but some entry has $1<g_z<M$, then $g_z$ and $M/g_z$ are coprime and both greater than one.
The pass stops and reports this factorization.
Otherwise every nonzero entry has $g_z=M$ and so is divisible by every prime of $M$.
The column then lies in $J(M)$, and we return the empty set of pivots, so that the residual is the column itself.

For a matrix with more than one column we split it and recurse as over a field, with the same formulas.
If one of the two recursive runs reports a factorization, so does the pass.
Otherwise the two properties pass from the halves to the whole matrix, by induction on the number of columns.
Let the left half return $I$ and $C$, form $A_R'=A_R-C\,A_R[I,{:}]$, and let the run on $A_R'$ return $J$ and $E$.
A zero row has zero coordinates in a pass and is never selected: for one column this holds because a pivot is a unit, and in general it follows from the formula for the combined coordinates.
The rows $I$ of $A_R'$ are zero, so $I$ and $J$ are disjoint and $E[I,{:}]=0$.
With $C[I,{:}]$ and $E[J,{:}]$ equal to identity matrices, the rows $I\cup J$ of $[\,C-E\,C[J,{:}],\ E\,]$ form an identity matrix.
The residual of the whole matrix is $B_L-E\,B_L[J,{:}]$ on the left half, where $B_L=A_L-C\,A_L[I,{:}]$ is the residual of the left half, and it is $A_R'-E\,A_R'[J,{:}]$ on the right half.
The entries of $B_L$ lie in the ideal $J(M)$ and stay in it when the multiples $E\,B_L[J,{:}]$ are subtracted.
The entries of $A_R'-E\,A_R'[J,{:}]$ lie in $J(M)$ by the induction hypothesis for $A_R'$.

We now solve the problem for $A$ modulo $M$.
Run a pass.
Suppose it reports a factorization $M=M_1M_2$ into coprime factors.
We solve the problem for the same matrix $A$ modulo $M_1$ and modulo $M_2$ recursively.
This gives sets $I_1$ and $I_2$ with coordinate matrices $C_1$ and $C_2$.
We extend both matrices by zero columns to the union $I_1\cup I_2$ and combine them entry by entry by the Chinese remainder theorem to a matrix $C$ modulo $M$.
Then $A-C\,A[I_1\cup I_2,{:}]$ vanishes modulo $M_1$ and modulo $M_2$, hence modulo $M$.
Suppose instead that the pass returns $I$ and $C$ with residual $B$.
If $B=0$ we are done.
If $B\neq 0$, take the representatives in $[0,M-1]$ of its entries and let $g$ be the greatest common divisor of $M$ and all these representatives.
Every prime of $M$ divides every entry of $B$, so $g>1$.
Some representative is nonzero and smaller than $M$, so $g<M$.
We solve the problem recursively for the integer matrix $B/g$ modulo $M/g$, and obtain rows $J$ and coordinates $E$ with $B/g=E\,(B/g)[J,{:}]$ modulo $M/g$.
Multiplying by $g$ gives $B=E\,B[J,{:}]$ modulo $M$.
The rows $I$ of $B$ are zero, so $J$ is disjoint from $I$, and
\[
A=C\,A[I,{:}]+B=C\,A[I,{:}]+E\bigl(A[J,{:}]-C[J,{:}]\,A[I,{:}]\bigr)
\]
shows that the coordinates $[\,C-E\,C[J,{:}],\ E\,]$ express $A$ through its rows $I\cup J$.
No step factors $M$.
The residual $B$ may consist of nilpotent residues, and the division by $g$ is what handles them.
A row of $A$ that is zero stays zero in every matrix that occurs, so it is never selected.

To bound the recursion we use $\log_2 M$ as a potential.
A factorization $M=M_1M_2$ preserves it, since $\log_2M_1+\log_2M_2=\log_2M$.
A division by $g$ lowers it by at least one, since $g\ge 2$.
A call that ends with $B=0$ has a modulus at least two and so uses up a potential of at least one.
By induction on $M$ there are at most $\log_2 M$ passes that run to the end and fewer than $\log_2 M$ factorizations, so there are $O(\log M)$ calls.
A pass that runs to the end selects at most one row for each column.
Hence at most $b\log_2 M$ rows are selected in all, and trivially at most $a$.
Each pass has the cost of the recursion over a field, counted in operations modulo $M$, and each such operation takes $\poly(L)$ bit operations, the computation of $g_z$ and of inverses of pivots included.
The coordinate matrices of successive calls are combined by products of the form $E\,C[J,{:}]$, in which the widths can exceed $b$ by a factor of at most $\log_2 M$.
Tiling these products into square blocks as before, and using arithmetic on numbers of at most $L$ bits, gives the stated cost, which includes the output of the coordinates.
\end{proof}

\subsection{Circuits applied to forms of small degree}\label{sec:src:12.2}

The sums of partition products of the preceding sections are set-multilinear, so that no variable occurs twice in a monomial.
Here the polynomial need not be set-multilinear.
It is supplied as $F=P(g_1,\dots,g_v)$, where $g_1,\dots,g_v$ are forms of small degree in the variables $x_1,\dots,x_t$ and $P$ is a circuit with $v$ inputs.
We call $x_1,\dots,x_t$ the native variables, to tell them apart from the formal symbols that are introduced below.
The outer circuit may be large and may use a gate many times, so $F$ can have very many monomials.
We want to decide whether $F$ is zero over a field or modulo an integer $M$, and in the second case to produce a circuit for the integer polynomial $F/M$.
Inputs of this form arise whenever a circuit is cut at its gates of small degree.
For a homogeneous circuit, the gates below the cut compute the forms $g_\ell$, and the part above the cut is the outer circuit $P$.
Every such circuit can be written in this way, in general with many forms, and the cost of the algorithm below is governed by the states that are reached, which depends on how the forms share the native variables.

The plan is to read the native variables in the order $x_1,\dots,x_t$ and to remove one variable at a time.
Recall that the Hasse derivatives $D^{\beta}g$ of a polynomial $g$ are defined by the expansion
\[
g(x+y)=\sum_{\beta}D^{\beta}g(x)\,y^{\beta},
\]
where $\beta$ runs over exponent vectors.
They make sense over every ring, because no division by a factorial occurs.
We write $D_{i,b}$ for the Hasse derivative of order $b$ in the single variable $x_i$, so $D_{i,b}=D^{be_i}$ with $e_i$ the $i$th unit vector.
Taking $y$ to be a multiple of $e_i$ in the expansion shows that the coefficient of $x_i^{b}$ in $g$, viewed as a polynomial in the other variables, is $D_{i,b}\,g$ with $x_i$ set to zero.
So taking the coefficient of a power of $x_i$ in a product of forms replaces the forms by their derivatives.
After $x_1,\dots,x_i$ have been read, what remains of $F$ is a combination of products of Hasse derivatives of the forms $g_\ell$, in which $x_1,\dots,x_i$ are set to zero.
We store such a combination as a vector of coefficients, with one coordinate for each monomial in formal symbols that stand for the derivatives, and we call the vector a Hasse state, or a state for short.
Reading a variable acts on states by linear maps, and every coefficient of $F$ is obtained from one initial state by $t$ such maps.
The polynomial $F$ is zero when the states that can be reached in this way all end in zero.

Two things keep the number of coordinates and the number of states down.
Firstly, a derivative of positive degree of $g_\ell$ vanishes once all the variables of $g_\ell$ have been set to zero, and $g_\ell$ is not changed by reading a variable that comes before its first one.
So at each position only the forms whose variables lie on both sides of the position need symbols for their derivatives.
The set of these forms changes as the position advances, and we think of it as a frontier that moves through the list of forms.
Secondly, we never work with all states.
We keep a list of states that generate those reached so far, and \cref{src:12.1} selects such a list.
The cost of the method is stated in terms of sizes that are measured during the run.
We give no bound on these sizes for general circuits, and the method is of use when they are small.

\begin{definition}\label{src:12.2:def1}
A composed input consists of the following data.
There are homogeneous polynomials $g_1,\dots,g_v$ in $x_1,\dots,x_t$, of degrees $1\le j_\ell\le h$, which we call the forms.
There is a division-free circuit $P$ with inputs $Y_1,\dots,Y_v$, given as a directed acyclic graph in which gates may be shared.
The polynomial under study is $F=P(g_1,\dots,g_v)$.
The input $Y_\ell$ has weight $j_\ell$ and constants have weight zero.
The weighted formal degree of a gate is this weight at a leaf, the larger of the two values at a sum, and the sum of the two values at a product.
We require that the weighted formal degree of the output of $P$ has been checked to be at most $d$.
The forms are supplied by their coefficient tables, or by circuits whose formal degree in the variables has been checked to be at most $h$.
We write $S$ for the length of the encoding of the input.
\end{definition}

A form of degree at most $h$ in $t$ variables has at most $\binom{t+h}{h}$ coefficients.
When a form is supplied by a circuit, the table of its coefficients is extracted through degree $h$ at a cost that is polynomial in $S$, $t$, $h$ and $\binom{t+h}{h}$.
In the integral case all scalars are integers that are written out or integers given by scalar circuits, that is, division-free circuits without variables.
The coefficients of the forms are then kept as such scalar circuits.
They are not expanded, since their values may be enormous.
A small factor that is not homogeneous can be split into its homogeneous pieces, each of which becomes a form of its own, with the same resources charged.
The bounds $d$ and $h$ concern formal degrees that have been checked on the integer objects.
We do not truncate an integer polynomial whose higher degree has not been checked because its reduction modulo $M$ has lower degree.
Throughout, the working ring is the field of the scalars, or $\Z/M\Z$ in the integral case, and $L=1+\ceil{\log_2M}$ as in \cref{src:12.1}.

The symbols of the method stand for Hasse derivatives of the forms.
We do not need a symbol for every derivative.
The derivatives of $g_\ell$ of a given order span a space of forms, or over $\Z/M\Z$ generate a module, and it is enough to have symbols for generators.

\begin{definition}\label{src:12.2:def2}
We give every form $g_\ell$ a tag, the index $\ell$, which marks everything that is derived from $g_\ell$.
A derivative $D^{\beta}g_\ell$ of order $\abs{\beta}=j_\ell-a$ is a form of degree $a$, and we call $a$ its remaining degree.
For each remaining degree $a$ with $1\le a<j_\ell$ we form the matrix whose rows are the coefficient vectors of all derivatives of $g_\ell$ of order $j_\ell-a$, and we apply \cref{src:12.1} to this explicit table.
The lemma selects some of these derivatives, whose coefficient vectors generate the span or the module of all of them, and it returns the coordinates of every derivative of this order through the selected ones.
In the top degree $a=j_\ell$ we keep $g_\ell$ itself, even when it is redundant over the working ring, for instance when it vanishes modulo $M$.
The selected derivatives, together with $g_\ell$, are the positive generators of tag $\ell$, and $B_\ell$ denotes their number.
A derivative of remaining degree zero is a constant.
It gets no symbol and is always treated as a scalar.
\end{definition}

A derivative of a generator is again a combination of generators.
Hasse derivatives compose by the rule
\[
D_{i,b}\,D^{\beta}=\binom{\beta_i+b}{b}D^{\beta+be_i},
\]
so the derivative $D_{i,b}$ of a generator of remaining degree $a$ is an integer multiple of a derivative of $g_\ell$ of remaining degree $a-b$.
It therefore lies in the module generated by the generators of that remaining degree.
Let $g_z$ denote a positive generator; the index $z$ will be the name of its symbol.
For every positive generator $g_z$ of remaining degree $a$ and every variable $x_i$ we have computed relations
\begin{equation}\label{eq:S17:local}
D_{i,b}\,g_z=\sum_{z'}r_{i,b,z',z}\,g_{z'}+M\,e_{i,b,z}\qquad(1\le b\le a).
\end{equation}
The sum runs over the positive generators $g_{z'}$ of the same tag and of remaining degree $a-b$.
For $b=a$ both sides are scalars, and the sum is to be read as a single scalar term, in which $g_{z'}$ stands for the constant $1$.
In the modular case \eqref{eq:S17:local} is an identity over the integers.
The coefficients $r_{i,b,z',z}$ are integers that represent the coordinates modulo $M$ returned by \cref{src:12.1}.
The identity is checked modulo $M$, and the error polynomial $e_{i,b,z}$ is then obtained by dividing the difference of the two sides by $M$, coefficient by coefficient, with the scalar carries from the proof of \cref{src:7.3}.
Over a field the error term is dropped.
All this preparation costs $\poly\bigl(S,t,h,\binom{t+h}{h},L\bigr)$ with absolute exponents, and it never computes the expanded height of a large integer scalar.

\begin{example}\label{src:12.2:ex1}
Let $g=x_1x_2+x_2x_3$ be the only form, of degree two, over a field.
Its derivatives of order one are $D_{1,1}\,g=x_2$, $D_{2,1}\,g=x_1+x_3$ and $D_{3,1}\,g=x_2$.
Two of them generate the span, say $g_{z_1}=x_2$ and $g_{z_2}=x_1+x_3$.
With $g_{z_0}=g$ this gives three positive generators, of remaining degrees $2$, $1$ and $1$.
The relations \eqref{eq:S17:local} for the variable $x_1$ are $D_{1,1}\,g_{z_0}=g_{z_1}$ and $D_{1,1}\,g_{z_2}=1$, and the other derivatives in $x_1$ of the generators vanish.
For $x_2$ the relations are $D_{2,1}\,g_{z_0}=g_{z_2}$ and $D_{2,1}\,g_{z_1}=1$, and for $x_3$ they are $D_{3,1}\,g_{z_0}=g_{z_1}$ and $D_{3,1}\,g_{z_2}=1$.
\end{example}

The states are written in coordinates given by monomials in the symbols.
The next definition fixes which monomials are needed at each position, using the degree bound $d$ and a bound on how often the derivatives of one form can occur in a monomial.

\begin{definition}\label{src:12.2:def3}
For each positive generator $g_z$ we introduce a formal variable $z$, its symbol.
A symbol carries two numbers.
Its cost is the degree $j_\ell$ of the form of its tag.
Its grade is its remaining degree.
The symbol of $g_\ell$ itself is the top symbol of tag $\ell$.

Fix the order $x_1,\dots,x_t$ of the native variables, and let $f_\ell$ and $l_\ell$ be the first and the last position $i$ such that $x_i$ occurs in the supplied description of $g_\ell$.
The cap $c_\ell$ bounds the number of occurrences of tag $\ell$ in a monomial of the formal expansion of $P$.
It is computed on the circuit: the count is one at the input $Y_\ell$ and zero at every other input, at a sum we take the maximum, and at a product the sum.
The value at the output may be lowered to $\floor{d/j_\ell}$.

An arena is a free module whose basis consists of all monomials in a prescribed set of symbols that have total cost at most $d$ and in which, for every tag $\ell$, the symbols of tag $\ell$ occur at most $c_\ell$ times in all.
For $0\le i\le t$, the cut $i$ is the position after $x_i$ and before $x_{i+1}$.
The arena at cut $i$ uses the following symbols.
A tag that is past its last variable, $l_\ell\le i$, contributes none.
A tag that has not started, $f_\ell>i$, contributes only its top symbol.
Every other tag contributes all its positive generators.
We write $W_i$ for the number of basis monomials of the arena at cut $i$; at cut $0$ only top symbols are used.
The intermediate arena at step $i$ is defined in the same way, except that the tags that contribute all their positive generators are those with $f_\ell\le i\le l_\ell$.
We call these tags active at step $i$.
The number of basis monomials of the intermediate arena is $W_i^{\circ}$.
\end{definition}

The cap is computed on the circuit as a graph.
It does not involve the number of ways in which the circuit can be expanded into monomials.
The intermediate arena at step $i$ contains the arenas at the cuts $i-1$ and $i$, and it is where the variable $x_i$ is processed.
For a supplied order of the variables the numbers $W_i$ and $W_i^{\circ}$ are explicit.
They can be found by enumeration, or they can be measured on the monomials that occur.
An arena is a free module on monomials.
We do not pass to a quotient by the relations among the generators, which form a nonlinear ideal that we do not know.
Different vectors of an arena may therefore stand for the same polynomial.
In \cref{src:12.2:ex1}, with $d=2$ and cap $1$, the arena at cut $0$ has the basis $\{1,z_0\}$, the arenas at the cuts $1$ and $2$ have the basis $\{1,z_0,z_1,z_2\}$, and the arena at cut $3$ has the basis $\{1\}$.

The algorithm can now be described, with the details left to the proof.
The initial state $v$ is the expansion of $P$ in the top symbols.
It is a vector of the arena at cut $0$ and it represents $F$.
For every variable $x_i$ and every exponent $a\le d$ there is a linear map $U_{i,a}$ from the arena at cut $i-1$ to the arena at cut $i$, which corresponds to taking the coefficient of $x_i^{a}$.
It is computed from a substitution on the symbols that imitates the shift of $x_i$ by a new variable $y$.
We call this substitution the formal Hasse shift at $x_i$.
Its data are the coefficients $r_{i,b,z',z}$ of \eqref{eq:S17:local}.
We picture each nonzero coefficient as an arrow from the symbol $z$ to the symbol $z'$, or to the scalars when $b$ is the grade of $z$.
A state of the form $U_{i,\alpha_i}\cdots U_{1,\alpha_1}v$ is called a prefix state at cut $i$, and the module generated by all prefix states at cut $i$ is the reachable module at cut $i$.
For each cut in turn, the algorithm computes a matrix $B_i$ whose columns are prefix states that generate the reachable module.
At the last cut the arena has the empty monomial as its only basis element, and $F$ is zero if and only if all columns of $B_t$ are zero.

In \cref{src:12.2:ex1} with $F=g$ the initial state is $z_0$.
The shift at $x_1$ sends it to $z_0+y\,z_1$, so $U_{1,0}\,z_0=z_0$ and $U_{1,1}\,z_0=z_1$.
The shift at $x_2$ sends $z_0$ to $z_0+y\,z_2$ and $z_1$ to $z_1+y$.
The shift at $x_3$ sends $z_2$ to $z_2+y$ and fixes $z_1$, and after it every monomial that still contains a symbol is discarded, because the form is past its last variable.
The exponent $(1,1,0)$ thus leads from $z_0$ through $z_1$ to the scalar $1$, which is the coefficient of $x_1x_2$ in $g$.
The exponent $(1,0,1)$ leads from $z_0$ through $z_1$ and again $z_1$ to $0$, and indeed $g$ has no term $x_1x_3$.

The theorem states that this gives a zero test with a witness, and an exact quotient modulo $M$, at a cost that is governed by the sizes of the arenas, by the number of arrows and by the number of columns that are kept.

\begin{headline}
\begin{theorem}\label{src:12.2}
Consider a composed input as in \cref{src:12.2:def1}, with the generators and arenas of \cref{src:12.2:def2,src:12.2:def3}, over a field or over the integers with a modulus $M$ given in binary.
There is a deterministic test that decides whether $F$ is the zero polynomial over the field, respectively modulo $M$.
When the test rejects, it returns a witness: an exponent vector $\alpha$ of the native variables such that the coefficient of $x^{\alpha}$ in $F$ is not zero over the field, respectively modulo $M$.
When it accepts in the modular case, it constructs a division-free integer circuit for $F/M$.

Let $E_i$ be the number of arrows of the shift at the variable $x_i$, that is, the number of nonzero coefficients $r_{i,b,z',z}$ in \eqref{eq:S17:local}, those of the scalar terms included.
Let $b_i$ be the number of reachable prefix columns that are selected at cut $i$; it is at most $W_iL$ over a modulus and at most $W_i$ over a field.
Put $n_i=(d+1)\,b_{i-1}$ and $W_*=\max(1,W_0,\max_iW_i^{\circ})$.
Apart from the polynomial preparation described above, a sufficient cost, which includes the output of the circuit, is a polynomial in $d$, $h$, $L$ and $\log(W_*S+t+2)$ times
\begin{equation}\label{eq:src:12.1}
SW_0^{2}+\sum_i\Bigl[(1+E_i)\,W_i^{\circ}\,b_{i-1}+\max(W_i,n_i)\,\min(W_i,n_i)^{\omega_0-1}\Bigr].
\end{equation}
Moreover the following hold.
\begin{enumerate}[label=(\roman*)]
\item Once a reachable module is zero, no later transition is needed.
\item Over a field the factor $L$ and the overhead for bit operations are omitted.
\item The dimensions of the arenas can be replaced by the numbers of monomials that the computation visits, stored in sparse dictionaries. These include the intermediate monomials that occur before cancellations modulo $M$.
\item The quotient circuit uses the original native variables, and one can maintain the indicated bound on the degree in these variables by separating the grades.
\item The measured sizes of the states are not assumed to be small for arbitrary input circuits.
\end{enumerate}
\end{theorem}
\end{headline}

\begin{proof}
The argument has two layers.
The first works over the working ring and gives the zero test.
It shows that the coefficient of $x^{\alpha}$ in $F$ equals $\lambda\,U_{t,\alpha_t}\cdots U_{1,\alpha_1}v$ for a fixed linear form $\lambda$, and it decides whether $\lambda$ vanishes on everything that can be reached.
The second layer repeats the computation over the integers.
Every identity of the first layer then holds up to a multiple of $M$, and such multiples arise in three places only: in the initial state, in the selection of generating columns, and in the relations \eqref{eq:S17:local}.
We keep each of them as an explicit quotient by $M$.
Their sum, taken along the run, is the circuit for $F/M$.

We begin with the initial state.
Substitute for each input $Y_\ell$ of $P$ the top symbol of tag $\ell$, and expand $P$ gate by gate as a polynomial in the top symbols.
The weighted formal degree and the caps can only grow from a gate to a gate that uses it.
So every gate on which the output depends satisfies the two constraints of the arena at cut $0$, and all monomials that occur are basis monomials of this arena.
A sum of two vectors of the arena costs $O(W_0)$ scalar operations and a product costs $O(W_0^{2})$, so the expansion costs $O(SW_0^{2})$ scalar operations.
In the integral case every coefficient is kept as a scalar circuit, shared between the gates, together with its residue in $[0,M-1]$.
The result is the initial state $v$.

A state gets its meaning from the following maps.
For $0\le i\le t$ let $\Phi_i$ send a monomial in the symbols to the product of the polynomials $g_z(0,\dots,0,x_{i+1},\dots,x_t)$ over its symbols $z$, and extend $\Phi_i$ linearly.
So $\Phi_i$ substitutes for every symbol its generator with $x_1,\dots,x_i$ set to zero.
By construction $\Phi_0(v)=F$ over the integers, and the same holds over a field.
At cut $t$ every form is past its last variable.
The arena at cut $t$ has the empty monomial as its only basis element, and $\Phi_t$ is the linear form $\lambda$ that reads the coordinate of this constant monomial.

Next we treat one variable $x_i$.
Let $y$ be a new variable.
By the definition of the Hasse derivatives in $x_i$ and by \eqref{eq:S17:local} we have, over the working ring,
\[
g_z(x+y\,e_i)=\sum_{b\ge 0}y^{b}\,D_{i,b}\,g_z(x)=g_z(x)+\sum_{b\ge 1}\sum_{z'}r_{i,b,z',z}\,y^{b}\,g_{z'}(x).
\]
On the symbols we imitate this by the simultaneous substitution
\begin{equation}\label{eq:S17:shift}
z\longmapsto z+\sum_{b,z'}r_{i,b,z',z}\,y^{b}z',
\end{equation}
in which the scalar term, with $b$ the grade of $z$, is included.
This is the formal Hasse shift at $x_i$.
It is a homomorphism from the polynomial ring in the symbols to the polynomial ring in the symbols and $y$.
We compute its action on a vector without writing down its matrix.
Each nonzero term of \eqref{eq:S17:shift} defines an elementary shear, the substitution $z\mapsto z+r\,y^{b}z'$ that changes the single symbol $z$ and fixes all other symbols.
We call $z$ the target of the shear and $z'$ the source of the added symbol; the grade of the target is larger than the grade of the source.
We apply the shears one after another to the current vector, in increasing order of the grade of the target, and in arbitrary order for one target.
The result is the simultaneous shift.
To see this, follow one symbol $z$.
The shears whose targets have smaller grade are applied earlier and leave $z$ fixed.
The shears with target $z$ turn it into the right side of \eqref{eq:S17:shift}.
Every later shear has a target different from $z$ whose grade is at least the grade of $z$, so it fixes $z$ and it fixes the symbols $z'$ that were added, whose grades are smaller.
So when a symbol of lower grade enters the image of a target, the stage at which this symbol was a target itself has already passed.
The composition of the shears and the simultaneous shift are ring homomorphisms that agree on every symbol, so they agree on the whole polynomial ring.
The opposite order would in general not be correct, because a symbol that has been added to $z$ would be shifted a second time.

A power $z^{j}$ of a target is shifted by the binomial formula $(z+r\,y^{b}z')^{j}=\sum_k\binom{j}{k}z^{j-k}(r\,y^{b}z')^{k}$ with ordinary integer binomial coefficients, which is valid in every characteristic.
One shear therefore maps a basis monomial to at most $d+1$ monomials.
Transforming a single column, with its coefficients of $y^{0},\dots,y^{d}$, thus costs $O\bigl((1+E_i)\,W_i^{\circ}\,\poly(d,\log W_*)\bigr)$.
This is far less than the size of a full transition matrix.
For the integral computation we apply the same shears, with the integers $r_{i,b,z',z}$, to a column with entries in $[0,M-1]$.
The entries of the transformed column have bit length polynomial in $d$, $L$, $\log W_*$ and $\log(2+E_i)$.
Indeed, at every intermediate stage the image of a basis monomial is a product of at most $d$ factors, one for each of its symbols, and each factor is a sum of at most $1+E_i$ terms with the small coefficients of the arrows.
The heights of the expanded scalars of the generators, which may be large, do not enter this bound.

The step from cut $i-1$ to cut $i$ is the following.
A vector of the arena at cut $i-1$ is regarded as a vector of the intermediate arena at step $i$.
We apply the formal Hasse shift at $x_i$.
The result stays in the intermediate arena, because a shear replaces a symbol by a symbol of the same tag or by a scalar, so that costs and occurrences of tags do not grow.
Then we discard every monomial that contains a symbol of a tag $\ell$ that finishes at position $i$, that is, with $l_\ell=i$.
Such a symbol stands for a homogeneous derivative of positive degree, and this derivative involves only variables of $g_\ell$, which lie among $x_1,\dots,x_i$.
Its restriction to $x_1=\dots=x_i=0$ is zero, and this holds over the integers.
So $\Phi_i$ kills the discarded monomials, and the deletion is exact: it produces no error term, not even a multiple of $M$.
A tag with $f_\ell>i$ is not touched by the shift, because $g_\ell$ contains none of the variables $x_1,\dots,x_i$; this is why such a tag needs only its top symbol.
What remains is a vector of the arena at cut $i$ whose entries are polynomials in $y$ of degree at most $d$.
We write $U_{i,a}$ for the linear map that sends the vector we started from to the coefficient of $y^{a}$ of the result.
Only the action of $U_{i,a}$ on given columns is ever computed.

These maps satisfy, over the working ring, the identities
\begin{equation}\label{eq:S17:transition}
\Phi_{i-1}(w)=\sum_a x_i^{a}\,\Phi_i(U_{i,a}\,w),\qquad [x^{\alpha}]F=\lambda\,U_{t,\alpha_t}\cdots U_{1,\alpha_1}v .
\end{equation}
For a single symbol the first identity is the Hasse formula in the variable $x_i$.
Setting $x_1=\dots=x_{i-1}=0$ in $g_z$ and expanding in powers of $x_i$ gives
\[
\Phi_{i-1}(z)=\sum_{b\ge 0}x_i^{b}\,\bigl(D_{i,b}\,g_z\bigr)(0,\dots,0,x_{i+1},\dots,x_t),
\]
and by \eqref{eq:S17:local} the right side is $\Phi_i$ applied to the shift of $z$, with $y$ replaced by $x_i$.
Both sides of the first identity are multiplicative in the symbols, so it holds for monomials, and by linearity it holds for all vectors $w$.
The deletion does not change the right side.
The second identity follows by applying the first one for $i=1,\dots,t$ to $F=\Phi_0(v)$ and using $\Phi_t=\lambda$.
We do not claim that the transitions for different variables commute on the arenas, which are redundant systems of coordinates.

Now we compute generators of the reachable modules.
By \eqref{eq:S17:transition} the polynomial $F$ is zero over the working ring if and only if $\lambda$ vanishes on the reachable module at cut $t$.
At cut $0$ the matrix $B_0$ has the single column $v$, or no column when $v$ is zero in the working ring.
Suppose that $B_{i-1}$ is known.
Its $b_{i-1}$ columns are prefix states at cut $i-1$ that generate all prefix states there, and each column is stored with the exponents $(\alpha_1,\dots,\alpha_{i-1})$ of its prefix.
Form the $n_i=(d+1)\,b_{i-1}$ candidate columns $U_{i,a}B_{i-1}$ for $0\le a\le d$.
They are prefix states at cut $i$.
They generate the reachable module at cut $i$, because every prefix state at cut $i$ is the image under some $U_{i,a}$ of a prefix state at cut $i-1$.
Apply \cref{src:12.1} to the transpose of the matrix of the candidates.
It selects some candidates, which form the columns of $B_i$, and it returns coordinate matrices $R_{i,a}$ with
\[
U_{i,a}B_{i-1}=B_i\,R_{i,a}\qquad(0\le a\le d)
\]
over the working ring.
By induction the columns of $B_i$ generate all prefix states at cut $i$.
With every selected column we store the exponents of its prefix.
By \cref{src:12.1}, $b_i\le W_i$ over a field and $b_i\le W_i\log_2M\le W_iL$ over a modulus.
At the end, the row $\lambda B_t$ is zero if and only if every coefficient of $F$ vanishes.
If an entry of $\lambda B_t$ is not zero, the stored exponents $\alpha$ of that column satisfy $[x^{\alpha}]F\neq 0$ by \eqref{eq:S17:transition}, and $\alpha$ is the witness.
If the reachable module at some cut is zero, so are all later ones, and no further transition is needed.

Every monomial of an arena has a total grade, the sum of the grades of its symbols, which is the degree of the form it stands for.
The map $U_{i,a}$ lowers the total grade by $a$.
To keep the bound on the degree in the native variables, we split the initial state according to its total grade and run the procedure once for each initial grade, selecting the columns of $B_i$ separately within each remaining grade.
There are at most $d+1$ such runs, and they are absorbed in the polynomial overhead.

Suppose now that we are in the modular case and that the test accepts.
We redo the computation over the integers.
From now on $B_i$ and $R_{i,a}$ denote the lifts with entries in $[0,M-1]$, and $U_{i,a}$ denotes the transition computed with the integer shift coefficients, as described above.
Three kinds of multiples of $M$ appear.

The first kind comes from the selection of the columns.
The literal scalar carry matrices
\[
C_{i,a}=\bigl(U_{i,a}B_{i-1}-B_i\,R_{i,a}\bigr)/M
\]
are computed by multiplying integer matrices with entries of bounded bit length and dividing every entry by $M$.
Their entries are integers, because the relation $U_{i,a}B_{i-1}=B_iR_{i,a}$ was checked modulo $M$.
The products are rectangular.
Their cost is bounded by the second term of \eqref{eq:src:12.1}, with an overhead polynomial in $d$ and $L$; when necessary, a product is split into at most $L$ extra blocks.

The second kind comes from the generators.
The exact defects $e_{i,b,z}$ of the generators yield suffix circuits: for a symbol $z$, let $E_{i,z}$ be the sum of the terms $x_i^{b}\,e_{i,b,z}$ over $b\ge 1$, with the earlier variables $x_1,\dots,x_i$ set to zero in $e_{i,b,z}$.
It is a circuit in the suffix variables $x_i,\dots,x_t$.
Write $U_i(x_i)=\sum_a x_i^{a}\,U_{i,a}$ for the transition with $y$ replaced by $x_i$.
The Hasse formula and \eqref{eq:S17:local}, read over the integers, give $\Phi_{i-1}(z)=\Phi_i\bigl(U_i(x_i)z\bigr)+M\,E_{i,z}$.
For a state monomial $s=z_1\cdots z_k$, which has $k\le d$ factors, we multiply these identities and telescope the product.
With $\phi_j=\Phi_{i-1}(z_j)$ and $\psi_j=\Phi_i\bigl(U_i(x_i)z_j\bigr)$ we have $\phi_j=\psi_j+M\,E_{i,z_j}$ and therefore
\[
\prod_{j=1}^{k}\phi_j-\prod_{j=1}^{k}\psi_j=M\sum_{j=1}^{k}\Bigl(\prod_{j'<j}\phi_{j'}\Bigr)E_{i,z_j}\Bigl(\prod_{j'>j}\psi_{j'}\Bigr).
\]
So there is an ordinary suffix circuit $E_{i,s}$, the sum on the right, with
\begin{equation}\label{eq:S17:monomial}
\Phi_{i-1}(s)=\Phi_i\bigl(U_i(x_i)\,s\bigr)+M\,E_{i,s},\qquad U_i(x_i)=\sum_a x_i^{a}\,U_{i,a}.
\end{equation}
The removal of the symbols of finished tags causes no extra defect, as shown above.
The telescoped sum for a monomial uses only polynomially many products of the suffix circuits of single generators, and these are built once and shared.

The third kind of error is in the initial state.
We set
\[
v=B_0\,\alpha_0+M\,v_{\mathrm{def}},
\]
where $\alpha_0=1$ if the residue of the initial state is not zero, and $\alpha_0$ is the empty vector otherwise.
The entries of $v$ are scalar circuits, and those of $v_{\mathrm{def}}$ are obtained from them by scalar carries.

Put $R_i(x_i)=\sum_a x_i^{a}R_{i,a}$, define $C_i(x_i)$ similarly, and propagate the vectors $\alpha_i=R_i(x_i)\,\alpha_{i-1}$.
The letters $\alpha_0,\alpha_1,\dots$ denote these vectors for the rest of the proof and no longer denote exponents.
The entries of $\alpha_i$ are polynomials in the prefix variables $x_1,\dots,x_i$.
Modulo $M$, the vector $B_i\alpha_i$ is the sum, over all exponent prefixes, of the monomial $x_1^{a_1}\cdots x_i^{a_i}$ times the prefix state of $(a_1,\dots,a_i)$.
Let $E_i^{\mathrm{suf}}$ denote the linear map that sends a state monomial $s$ to $E_{i,s}$; it is not to be confused with the number $E_i$ of arrows.
We extend $\Phi_i$ and $E_i^{\mathrm{suf}}$ linearly to vectors whose entries are polynomials in prefix variables.
The prefix coefficients stay outside the substitution of the suffix polynomials.
The exact identity for one step is
\begin{align*}
\Phi_{i-1}(B_{i-1}\alpha_{i-1})&=\Phi_i(B_i\alpha_i)\\
&\quad+M\,\bigl\{\Phi_i\bigl(C_i(x_i)\,\alpha_{i-1}\bigr)+E_i^{\mathrm{suf}}(B_{i-1}\alpha_{i-1})\bigr\}.
\end{align*}
To verify it, apply \eqref{eq:S17:monomial} to every monomial of $B_{i-1}\alpha_{i-1}$.
This gives $\Phi_i\bigl(U_i(x_i)B_{i-1}\alpha_{i-1}\bigr)+M\,E_i^{\mathrm{suf}}(B_{i-1}\alpha_{i-1})$, and by the definition of the carry matrices
\[
U_i(x_i)\,B_{i-1}\,\alpha_{i-1}=B_i\,R_i(x_i)\,\alpha_{i-1}+M\,C_i(x_i)\,\alpha_{i-1}=B_i\,\alpha_i+M\,C_i(x_i)\,\alpha_{i-1}.
\]

On acceptance the final scalar row $\lambda B_t$ is divisible by $M$ entry by entry.
We add the identities for $i=1,\dots,t$ to $F=\Phi_0(B_0\alpha_0)+M\,\Phi_0(v_{\mathrm{def}})$ and use $\Phi_t=\lambda$.
The sum telescopes and gives the integer circuit
\[
F/M=\Phi_0(v_{\mathrm{def}})+(\lambda B_t/M)\,\alpha_t+\sum_i\bigl\{\Phi_i\bigl(C_i(x_i)\,\alpha_{i-1}\bigr)+E_i^{\mathrm{suf}}(B_{i-1}\alpha_{i-1})\bigr\}.
\]
All divisions that occur are divisions of explicit scalars, or of scalar circuits by carries.
None of them divides a polynomial in the native variables.
The products of prefix and suffix polynomials keep their respective sets of native variables and their bounds on the remaining grade.
If the reachable module becomes zero at some step, we keep the carry term of that step and stop.

It remains to account for the cost.
The expansion of the initial state gives the term $SW_0^{2}$.
At step $i$ the $b_{i-1}$ columns of $B_{i-1}$ are transformed, each at the cost found above, which gives the first term in the bracket.
Creating the rectangular matrix of candidates, selecting from it by \cref{src:12.1}, the products for the carries, and all wires of the circuit are charged by \eqref{eq:src:12.1}.
For the sparse implementation we store the finite lists of monomials that are touched by the lifted shears and by the products of the outer circuit.
These lists include the monomials that carry integer coefficients which cancel only modulo $M$, since they enter the carries.
All other monomials are omitted because the expansion that was computed is zero there, and not because sparsity was assumed.
The same accounting, with the sizes of the unions of these lists in place of the dimensions of the arenas, proves the version that is sensitive to the support.
\end{proof}

The sizes in \eqref{eq:src:12.1} can be bounded by simple counting, and the count shows which inputs are favourable.

\begin{example}\label{src:12.2:ex2}
Put $J=\min_\ell j_\ell$ and $D=\floor{d/J}$, and let $A_i=\{\ell: f_\ell\le i\le l_\ell\}$ be the set of tags that are active at step $i$.
Then
\[
W_0\le\binom{v+D}{D},\qquad W_i^{\circ}\le\binom{v+D}{D}\prod_{\ell\in A_i}\binom{B_\ell+c_\ell}{c_\ell}.
\]
Indeed, a monomial of cost at most $d$ has at most $D$ symbols, and there are $\binom{v+D}{D}$ monomials of degree at most $D$ in the $v$ top symbols.
This counts the top symbols, in particular those of the tags that have not started.
For an active tag there are $\binom{B_\ell+c_\ell}{c_\ell}$ monomials of degree at most $c_\ell$ in its $B_\ell$ positive generators.
The bound multiplies these counts and ignores the constraint on the total cost after that.

In particular the cost can be controlled by the degrees and caps of the forms that are active at the same time.
The set of all derivatives of all forms, which may be far larger, does not enter.
An example of this kind uses many forms of degree six on overlapping intervals of the variable order, such that at most a constant number of tags are active at any step and the caps are constant.
Each sextic may have its full span of cubic derivatives.
The moving count $W_i^{\circ}$ remains much smaller than the arena that is built from all positive derivatives of all the forms at every position.
The exponent calculation for this example is given in \cref{app:PJ:sextic}, and examples of the same kind in which the set of all derivatives is large are given in \cref{app:PJ:large-derivatives}.
\end{example}

\begin{remark}\label{src:12.2:rem1}
\Cref{src:12.2} bounds the cost by quantities that are measured on the given input.
Neither the zero test nor the proof of the exact quotient supplies an economical bound on the number of reachable states for the class of unrestricted circuits.
\end{remark}

\subsection{Projection onto profiles}\label{sec:src:12.3}

The second kind of algorithm splits a polynomial into graded pieces.
Suppose that every variable is given a vector of $k$ integers, and that a monomial is given the sum of the vectors of its variables.
With $k=1$ and all vectors equal to $1$ this sum is the degree.
With the variables in $k$ groups and the $j$th unit vector on the variables of the $j$th group, it is the vector of the degrees in the groups.
The polynomial is the sum of its pieces of constant vector, and we want a circuit for each piece that occurs, given a circuit for the whole polynomial.
We want this without divisions, so that it applies over $\Z/M\Z$ and to integer circuits whose scalars are never expanded.
The cost should be governed by the number $r$ of pieces that occur, since the number of possible vectors can be far larger.

The idea is to hash.
An additive map $h$ from $\Z^{k}$ to $\Z/p\Z$ is applied to the vectors, and a power of a new variable $Z$ with $Z^{p}=1$ is attached to every variable according to the hash of its vector.
Because $h$ is additive, every monomial is then multiplied by $Z$ to the power of the hash of its own vector.
The $p$ coordinates of the output are the sums of the pieces in the $p$ classes of the hash, and a piece that is alone in its class has been extracted.
When few pieces occur, a few hashes from a small explicit family separate all of them.

\begin{definition}\label{src:12.3:def1}
Give every native variable $x_i$ an integer vector $g_i\in\Z^{k}$, its grade.
The profile of a monomial is the sum of the grades of its variables, counted with multiplicity.
We assume that all profiles lie in a box, supplied or computed, with side lengths at most $B$, so that two profiles differ by at most $B$ in every coordinate.
For a polynomial $F$ and a profile $\pi$ we write $F_\pi$ for the sum of all terms of $F$ whose monomials have profile $\pi$.
This is the entire component of $F$ on the profile, a polynomial, and it is not the sum of its coefficients.
A profile $\pi$ is occupied if $F_\pi\neq 0$.
The map $F\mapsto F_\pi$ is the projection onto the profile $\pi$, or profile projection.
\end{definition}

In this subsection $g_i$ denotes a grade.
The forms of \cref{sec:src:12.2}, and the grades of the symbols there, play no role here.
Components of distinct profiles have disjoint sets of monomials.
A sum of components therefore vanishes only if each of them vanishes, and this is true over every coefficient ring, including a ring with zero divisors.
The operations that we describe first do not depend on the characteristic of the coefficient ring.

\begin{definition}\label{src:12.3:def2}
For a prime $p$ and an element $z\in\F_p$, the index hash of a profile $\pi$ is
\[
h_{p,z}(\pi)=\sum_{j=1}^{k}\pi_j\,z^{j-1}\bmod p .
\]
Choose $K$ distinct primes, all at least $p_0$, where $p_0>k$.
The hash family consists of the maps $h_{p,z}$ for these primes $p$ and all $z\in\F_p$, and we assign the probability $1/(Kp)$ to the pair $(p,z)$.
\end{definition}

So a random hash is obtained by choosing one of the $K$ primes uniformly and then $z$ uniformly in $\F_p$.
The probabilities serve only for averaging.
The family and its whole distribution are explicit, and the algorithms below go through all of it.
By the usual elementary bound $p_j=O(j\log(j+1))$ for the $j$th prime, the primes can be chosen by a deterministic sieve, and their numerical size is polynomial in $K$ and $p_0$.
The next lemma bounds the probability that a random hash fails to separate two given profiles.

\begin{lemma}\label{src:12.3:lem1}
Let $H=\ceil{\log_2(B+1)}$.
If $\pi\neq\pi'$ are profiles in the box, the probability that $h(\pi)=h(\pi')$ for a random hash $h$ of the family is at most
\begin{equation}\label{eq:src:12.2}
\delta=H/K+(k-1)/p_0 .
\end{equation}
\end{lemma}

\begin{proof}
Some coordinate of $\pi-\pi'$ is a nonzero integer of absolute value at most $B$.
A prime that divides every coordinate of the difference divides this integer, and a nonzero integer of absolute value at most $B$ has at most $\log_2B\le H$ distinct prime factors.
So at most $H$ of the $K$ primes divide every coordinate difference.
At each other prime $p$ of the family the polynomial $\sum_j(\pi_j-\pi'_j)z^{j-1}$ is not zero modulo $p$.
Its degree is at most $k-1$, so it has at most $k-1$ roots $z\in\F_p$, and the two profiles collide only at these.
The collision probability is therefore at most $H/K$ for the primes of the first kind plus $(k-1)/p\le(k-1)/p_0$ for the others.
\end{proof}

The hashes are applied to the integer grades.
They are not evaluations of the native variables at points of the coefficient ring.
Let $h$ be a hash of the family, with prime $p$, and let $F$ be given by an ordinary circuit over a coefficient ring $A$.
We substitute $x_i\mapsto x_i\,Z^{h(g_i)}$ and evaluate the circuit in the cyclic algebra $A[Z]/(Z^{p}-1)$, which is free of rank $p$ over $A$.
Every gate now carries an array of $p$ polynomials.
Addition is entry by entry and multiplication is cyclic convolution of arrays.
We call the resulting circuit the cyclic lift of the source circuit for the hash $h$.
Since $h$ is additive modulo $p$, a monomial of profile $\pi$ is multiplied by $Z^{h(\pi)}$, and the lift outputs $\sum_aZ^{a}\,P_{h,a}F$ with
\[
P_{h,a}F=\sum_{\pi:\ h(\pi)=a}F_\pi .
\]
We call the set of profiles with $h(\pi)=a$ the bin $a$ of the hash, and $P_{h,a}F$ the polynomial of this bin.
The output coordinates of the lift are thus the polynomials of the bins themselves.
All operations are division-free over the original coefficient ring.
Grades with negative entries cause no difficulty, since the exponents of $Z$ are taken modulo $p$.
By a projected circuit we mean a circuit that is obtained from such lifts: the polynomial of a bin, a sum of such polynomials, or one of the refinements by a second cyclic variable that are used in the proof below.

The first result extracts all components when the occupied profiles are known, and finds them with the help of a zero test when they are not.

\begin{proposition}\label{src:12.3}
Let $F$ be given by an ordinary circuit, the source, with grades and a box as in \cref{src:12.3:def1}.
\begin{enumerate}[label=(\roman*)]
\item If a list of all $r$ occupied profiles is known, all components $F_\pi$ can be output by $O(\log(r+2))$ ordinary cyclic lifts of the source.
Every lifted array has prime length $\widetilde{O}\bigl((r+1)(k+\log(B+2)+1)\bigr)$.
\item Alternatively, suppose that a formal zero oracle for the supplied projected circuits is available and that its calls are charged.
Then one can discover an unknown profile support of size $r$ and verify its completeness, using a number of oracle calls that is polynomial in the source encoding, $r$, $k$, $\log(B+2)$ and the bit lengths of the grades.
\end{enumerate}
No sparsity of the individual components is assumed: a component may have any number of monomials.
\end{proposition}

\begin{proof}
For (i), use $K$ and $p_0$ such that $(r-1)\delta<1/4$ in \eqref{eq:src:12.2}.
This holds for $K>8rH$ and $p_0>8rk$.
If the family consists of the $K$ smallest primes above $p_0$, the prime bound shows that all of them have size $\widetilde{O}((r+1)(k+\log(B+2)+1))$.
We say that a hash isolates a profile of the list if no other profile of the list falls into the same bin.
A given profile collides with each of the other $r-1$ profiles with probability at most $\delta$, so it is isolated by at least $3/4$ of the hash distribution.
Proceed greedily.
Choose a hash that isolates the largest number of profiles that are still unassigned, where isolation is always meant relative to the whole list.
By averaging over the family, it isolates at least $3/4$ of the unassigned profiles.
For each of them the polynomial of its bin equals its component, because every other occupied profile lies in another bin.
Assign these components to their bins and repeat.
The number of unassigned profiles drops by a factor of four each time, which gives the logarithmic bound on the number of lifts.
Each component is output as the polynomial of a bin, and the table of its monomials is never expanded or stored.

For (ii), fix for the moment a cap $r$ on the number of occupied profiles, and choose the family as in (i).
The procedure maintains the pure components that have been recovered, each with its profile, and the residual, which is $F$ minus these components.
Call a bin of a hash active if its polynomial for the residual is not zero.
Different bins have disjoint sets of monomials, so a sum of bins is zero only if each of them is.
For each hash we therefore find the active bins by calling the zero oracle on sums of bins and subdividing in two, and we abort the search when the count exceeds the remaining cap.
Select a hash with the largest number of active bins.
Suppose that the cap holds and that the residual has $r'$ occupied profiles.
By the averaging argument of (i) some hash isolates at least $3r'/4$ of them, and each isolated profile has an active bin of its own, so the selected hash has at least $3r'/4$ active bins.
If it has $b$ active bins and $s$ of them contain a single occupied profile, then the other $b-s$ bins contain at least two each.
So $r'\ge s+2(b-s)$, and hence $s\ge 2b-r'\ge r'/2$.

The bins with a single profile can be certified without opening their coefficients.
For each grade coordinate $j$ we use distinct auxiliary primes $q$ whose product is greater than $B$, and we project the bin also onto that coordinate modulo each prime.
This is done with a second cyclic variable $Y$, with $Y^{q}=1$, which is attached to $x_i$ with the exponent $(g_i)_j$.
The sub-bins of the refinement collect the profiles $\pi$ of the bin according to the residue of $\pi_j$ modulo $q$.
We require that every such refinement has exactly one nonzero sub-bin, and we check this by formal zero tests on halves of the list of sub-bins.
Suppose that a bin passes these tests and contains two distinct occupied profiles.
They differ in some coordinate $j$ by a nonzero amount of absolute value at most $B$, hence they differ modulo one of the auxiliary primes $q$ and fall into different sub-bins.
Both sub-bins are nonzero, because different profiles have disjoint sets of monomials, and this contradicts the test.
So a certified nonzero bin contains exactly one occupied profile.
The Chinese remainder theorem in the known box recovers this profile from its residues, and the polynomial of the bin equals its component.
A bin with a single occupied profile passes all the tests, so the test certifies exactly the bins that are pure.

We remove all newly certified components from the residual and repeat, until the residual has been tested to be zero.
If the cap holds, at least half of the remaining profiles are certified each time, so the procedure ends after $O(\log(r+2))$ repetitions; if it has not ended by then, the cap fails.
This argument proves success under the cap.
The purity tests and the final zero test of the residual prove soundness for every input.
Doubling the cap until the procedure succeeds finds the unknown size of the support.

For all these tests we lift the original circuit to the algebra with the one cyclic variable $Z$ or with the two cyclic variables $Z$ and $Y$, and we subtract the components that were certified before, which are selected by their explicit profile labels.
A circuit that has already been lifted is not lifted again.
The dimensions of the arrays, the number of hashes and the number of binary subdivisions are polynomial in the parameters named in the statement.
The final shared output is rebuilt from the verified support by the construction of (i).
Classical cyclic convolution of arrays of length $p$ uses $O(p^{2})$ ring operations.
With the division-free convolution over arbitrary rings of Cantor and Kaltofen \cite[Theorem 2]{CK87}, the shared output has size $\widetilde{O}\bigl(S(r+1)(k+\log(B+2)+1)\bigr)$ for a source circuit of size $S$.
This faster bound concerns the output only.
It does not make the zero oracle free, and it does not cover the time of the discovery.
With classical convolution the bound is $O\bigl(S(\max p)^{2}\log(r+2)\bigr)$ instead.
\end{proof}

\subsection{Energies and heavy profiles}\label{loc:S17:energy}

The discovery procedure of \cref{src:12.3} only asks whether sums of bins vanish, and its cost grows with the number of occupied profiles.
When very many profiles are occupied, one may still want the few that carry most of the polynomial.
Zero tests cannot tell a large component from a small one, as \cref{src:12.3:rem2} below makes precise, whereas sums of squares of coefficients can.
For the typed coefficient arrays of the earlier sections such sums are computed by the norm algorithms of \cref{sec:src:5,sec:src:11}, which return numbers and not only answers to zero tests.
We call the weighted sum of the squares of the coefficients on a profile the energy of the profile.
From the energies of the bins we find the profiles of large energy, and for a given list of profiles we output their components up to a small error.

\begin{definition}\label{src:12.3:def3}
Let $F$ be a typed coefficient tensor with entries $F[u]$, where $u=(u_1,\dots,u_d)$ is a tuple of labels, one for each group.
Assume that each label of each group is given an integer vector grade, and let the profile $\pi(u)$ be the sum of the grades of $u_1,\dots,u_d$, as in \cref{src:12.3:def1}.
Let $\omega(u)=\prod_i\omega_i(u_i)$ with explicit nonnegative rational weights $\omega_i$.
The energy of a profile $\pi$ and the total energy are
\[
E_\pi=\sum_{u:\ \pi(u)=\pi}\omega(u)\,\abs{F[u]}^{2},\qquad E=\sum_\pi E_\pi .
\]
The entries of $F$ may be rational or complex rational, and they are charged at their explicit bit heights.
For a hash $h$ of the family, a grade coordinate $j$ and an auxiliary prime $q$ as in the proof of \cref{src:12.3}, the bucket energies are
\[
\mathcal{E}_h[a]=\sum_{h(\pi)=a}E_\pi,\qquad \mathcal{E}_{h,j,q}[a,b]=\sum_{h(\pi)=a,\ \pi_j\bmod q=b}E_\pi .
\]
For an array $G$ on the same labels we write $\norm{G}^{2}=\sum_u\omega(u)\,\abs{G[u]}^{2}$, so that $\norm{F_\pi}^{2}=E_\pi$.
\end{definition}

The first array gives the energy of each bin of a hash, and the second gives the energies of the sub-bins of a double refinement.
We describe two ways to compute them.
The main one applies to a sum of $N$ explicit partition products whose scopes have size at most $(1-\eta)d$ for a fixed $\eta>0$.
Expand the squared coefficient $\abs{F[u]}^{2}$ into its ordered pairs of terms, the cross terms included.
For one pair, the sum over $u$ is a contraction of two partition products, together with one array for each group that holds the weight $\omega_i(u_i)$ and the power of the cyclic variable given by the grade of $u_i$.
This array depends on one group only.
We attach it to the unique factor of the first term whose scope contains the group, and we work over the finite free cyclic algebra with one index coordinate, or with two for a double refinement.
The coefficient of $Z^{a}$, or of $Z^{a}Y^{b}$, in the sum over all pairs is then the bucket energy.
Each pair is a contraction over two partitions, and the contraction of \cref{sec:src:11.3} that is based on free triples is valid for two partitions with arbitrary admissible crossing scopes.
It computes each of these arrays in bit time
\[
\poly\bigl(N,d,p,q,\text{entry bits},\log(2m)\bigr)\,m^{(1-\epsilon)d}
\]
with a fixed $\epsilon>0$.
All denominators are cleared by a common scale before the exact contraction, which does not change the relative energies.
Complex rational entries are handled by writing out the conjugate and working with pairs of integers.
With bounded entry heights the ordinary integer bit bounds of that contraction apply, cyclic convolution included.
No positivity is assumed for the individual signed terms.
The sum over pairs computes the true norm of the sum of the terms.
The sum of the norms of the terms would be a different and wrong quantity.

\begin{remark}\label{src:12.3:rem1}
For terms that are supplied as tensor-tree networks with arbitrary layouts, as in \cref{sec:src:7.4}, there is a second way to obtain the same arrays.
For each ordered pair of layouts use independent bond indices and shared physical label indices.
Supply and check an elimination order on the primal graph of all index scopes of that pair.
A variable is eliminated by multiplying its incident factors and summing over it.
If the maximum number of remaining neighbours in the order is $\kappa$, and $D$ is the maximum size of an index alphabet or of a bond, the cost is $D^{\kappa+1}$ times a polynomial in the complete input, the cyclic widths and the entry heights.
This gives the same single and double energy arrays.
Terms with different layouts are allowed, and no small common width for the union of all layouts is asserted.
The exact bit heights follow because each original factor is counted once in a partial network and each summation adds the logarithm of the number of its labels.
The elimination orders of the pairs and their costs are measured on the input.
They are not assumed for all possible networks.
\end{remark}

The next theorem has two parts.
The first finds all profiles that carry at least a fraction $\theta$ of the total energy.
The second takes any list of target profiles and outputs polynomials that contain the target components unchanged and differ from them only by a small part of the energy outside the list.
These outputs are polynomials of bins of a few cyclic lifts, which we call output lifts.

\begin{theorem}\label{src:12.4}
Let $F$ be a typed coefficient tensor with grades, weights and energies as in \cref{src:12.3:def3}.
\begin{enumerate}[label=(\roman*)]
\item Let the energy $E$ be nonzero and let $0<\theta\le 1$.
If the bucket energy arrays above are computable at the charged costs, there is a deterministic explicit list $T$ that contains all profiles of energy at least $\theta E$ and no profile of energy smaller than $7\theta E/8$.
In particular $\abs{T}\le 8/(7\theta)$.
The overhead in the number and sizes of the bucket arrays, in arithmetic comparisons, in Chinese remaindering and in profile labels is polynomial in $k$, $\log(B+2)$, $1/\theta$ and the charged encodings.
No cap on the occupied support is assumed.
\item Let $T$ be any list of $r\ge 1$ distinct profiles, supplied or found, and let $0<\epsilon<1$.
One can construct approximate profile outputs $\widehat{F}_\pi$, for $\pi\in T$, using only $O(\log(r+2))$ cyclic lifts of the source and no rational averaging, such that in $\widehat{F}_\pi$ every coefficient of the target $F_\pi$ is unchanged and every other target is absent, and
\[
\sum_{\pi\in T}\norm{\widehat{F}_\pi-F_\pi}^{2}\le\epsilon^{2}\sum_{\nu\notin T}E_\nu .
\]
The chosen prime lengths are $\widetilde{O}\bigl((r+1)(k+\log(B+2)+1)/\epsilon^{2}\bigr)$.
With $r^{2}$ in place of $r$ in the hash size, one also guarantees that the norm of the sum of the errors is at most $\epsilon\bigl(\sum_{\nu\notin T}E_\nu\bigr)^{1/2}$.
The selection of the hashes costs the energy arrays and a polynomial in their encodings.
The source circuit must be supplied or constructed; for the partition products one lists the local factor polynomials.
\end{enumerate}
\end{theorem}

\begin{proof}
Both parts rest on one observation.
The energy of the bin that contains a profile $\pi$ is $E_\pi$ plus the energy of the other profiles in the bin, which we call the leakage.
The leakage is nonnegative, and by \cref{src:12.3:lem1} it is small on average over the hash family.

For (i) choose the parameters of \eqref{eq:src:12.2} such that $\delta\le\theta/8$.
Fix a profile $\pi$ in the box.
Every other profile falls into the bin of $\pi$ with probability at most $\delta$, so the leakage into this bin has expectation at most $\delta E$.
Some hash has leakage at most the expectation, and consequently
\[
E_\pi\le u_\pi:=\min_h\mathcal{E}_h[h(\pi)]\le E_\pi+\delta E .
\]
The list is computed as follows.
For every hash inspect the bins of energy at least $\theta E$; there are at most $1/\theta$ of them.
The auxiliary primes are distinct primes with product greater than $B$, as in the proof of \cref{src:12.3}.
In each inspected bin, and in each refinement by a grade coordinate and an auxiliary prime, look for a residue that carries a strict majority of the energy of the bin.
If a majority exists in every refinement, reconstruct the candidate tuple by the Chinese remainder theorem in the box, and discard tuples that are incompatible with the box.
Remove duplicates, and retain a candidate $\pi$ if and only if $u_\pi\ge\theta E$.

Let $\pi$ be a profile with $E_\pi\ge\theta E$, and consider it at a hash of minimal leakage.
The leakage there is at most $\delta E\le\theta E/8$, which is less than $E_\pi$.
So $\pi$ strictly dominates its bin, the bin has energy at least $\theta E$, and in every refinement the residue of $\pi$ has the strict majority.
Hence $\pi$ is reconstructed, and it is retained because $u_\pi\ge E_\pi\ge\theta E$.
Conversely a retained profile has energy at least $u_\pi-\delta E\ge(\theta-\delta)E\ge 7\theta E/8$.
The check of the minimum is essential.
Without it, majority residues that come from unrelated profiles could produce a tuple that was never occupied.
The energies of the retained profiles add up to at most $E$, so there are at most $8/(7\theta)$ of them.
With $\delta\le\theta/8$ the number of primes and their sizes are polynomial in $k$, $\log(B+2)$ and $1/\theta$, which gives the stated overhead.

For (ii) write $E_{\mathrm{tail}}=\sum_{\nu\notin T}E_\nu$ and use parameters with $\delta\le\epsilon^{2}/(4r)$.
Fix a target $\pi\in T$.
It collides with each of the other $r-1$ targets with probability at most $\delta$, and $(r-1)\delta<1/4$, so the set of hashes that isolate $\pi$ from all other targets has weight at least $3/4$.
On this set the observed energy of the bin of $\pi$ is $E_\pi$ plus the leakage from the tail, that is, from the profiles outside $T$.
The tail leakage has expectation at most $\delta E_{\mathrm{tail}}$ over the whole family and is nonnegative, so its conditional mean on the isolating set is at most $(4/3)\,\delta E_{\mathrm{tail}}$.
Compute the weighted median of the observed energies on this set.
The energy $E_\pi$ need not be known for this, since it shifts all observed energies by the same amount.
At least half of the isolating set, hence at least $3/8$ of the whole hash distribution, isolates $\pi$ and has observed energy at most the median.
A nonnegative quantity has a median of at most twice its mean, so every such hash has leakage at most $(8/3)\,\delta E_{\mathrm{tail}}$.
Call these hashes good for $\pi$.

Greedily choose a hash that is good for the largest number of unassigned targets, and assign these targets to it.
By averaging, at least a fraction $3/8$ of the unassigned targets is covered at each step, so only logarithmically many lifts are needed.
Take the output $\widehat{F}_\pi$ to be the polynomial of the bin of $\pi$ in the lift assigned to $\pi$.
It contains the desired component $F_\pi$ with its original coefficients, none of the other targets, and some unmodified components of the tail.
Components of different profiles have disjoint coefficient supports, so the squared error $\norm{\widehat{F}_\pi-F_\pi}^{2}$ is the leakage of the bin, which is at most $(8/3)\,\delta E_{\mathrm{tail}}\le(2/3)\,\epsilon^{2}E_{\mathrm{tail}}/r$.
Summing over the $r$ targets gives the stated inequality.
For the guarantee on the sum of the errors take $\delta\le\epsilon^{2}/(4r^{2})$.
Each error then has norm at most $\epsilon E_{\mathrm{tail}}^{1/2}/r$, and by Cauchy's inequality the norm of the sum of the $r$ errors is at most $\epsilon E_{\mathrm{tail}}^{1/2}$.
The condition on $\delta$ is met by primes of the stated lengths, as in the proof of \cref{src:12.3}.
No averaging of coefficients, no rounding of output polynomials and no inverse of a scalar is used in the output circuit.
The fast shared output size follows as in \cref{src:12.3}, while the selection of the hashes and the numerical computation of the energies are charged separately.
\end{proof}

\begin{remark}\label{src:12.3:rem2}
\Cref{src:12.3,src:12.4} separate exact support from approximation.
Suppose that $F$ has at most $r$ profiles that carry all but $\epsilon_0^{2}E$ of the energy.
Take $\theta=\theta_0^{2}/\max(1,r)$ in the first part of \cref{src:12.4}.
At most $r$ profiles of that set of high mass can be omitted from the list, each of energy below $\theta E$, so the omitted energy is at most $(\epsilon_0^{2}+\theta_0^{2})E$.

Conversely, testing whether subsets of profiles are zero cannot find a heavy profile on an arbitrary support.
Keep a fixed large list of occupied profiles, give one designated coefficient an arbitrarily large amplitude, and leave every other amplitude equal to one.
All answers that depend on the support only are identical as the designated index varies.
This is an obstruction for one interface of observation.
It is no lower bound against inspecting coefficients, and none against the energy algorithms above.
In the other direction, the approximate construction does not yield an exact projector for arbitrary support at a fixed resource budget as the error tolerance goes to zero.
\end{remark}

\subsection{Summed products of several partition products}\label{sec:src:12.4}

The third topic is a certificate for a single product identity modulo $M$.
Its objects are libraries.
A library is a finite list of partition products with integer entries on the same $d$ groups.
Recall from \cref{sec:src:7.3} that a partition product is a product of factor tables whose scopes are disjoint and together contain all groups, where the scope of a factor is the set of groups whose labels it reads.
We view a library $U$ as a matrix.
Its columns are the coefficient arrays of its terms, so its rows are indexed by the label tuples $u\in[m]^{d}$, and for an integer vector $a$ the product $Ua$ is the coefficient array of the combination of the terms with coefficients $a$.
The matrix is never written out.
Each column is supplied through its factor tables, and the columns are not treated as free inputs with $m^{d}$ expanded rows.
The number of columns is the width of the library.

The certificates of \cref{loc:S17:repair} are verified through sums, over all label tuples, of products of four columns.
A coefficientwise product of $q$ such columns, which occurs inside a summed coefficient moment, need not have an ordinary succinct circuit of its own.
Its sum over all label tuples can still be computed below the cost $m^{d}$ of going through all of them.
The proof of \cref{src:7.3} contains an argument for this, in which every factor avoids one of three colours.
The next proposition states the explicit exponent that this argument gives for $q$ partition products.
It also gives a circuit for the coefficientwise product as a polynomial, whose coefficient at a label tuple is the product of the $q$ coefficients there; we call it a symbolic circuit.

\begin{proposition}\label{src:12.5}
For fixed $q\ge 2$ put
\[
\gamma_q=3(2/3)^{q}-3(1/3)^{q}\qquad\text{and}\qquad\beta_q=1-(1-\omega_0/3)\,\gamma_q .
\]
For $q$ explicit partition products on $d$ coefficient groups of alphabet size at most $m$, with all scopes at most $h$, their exact summed coefficientwise product can be computed using
\[
\poly(d)\,\Bigl(m^{h}+m^{\beta_qd+O(\sqrt{qdh}+1)}\Bigr)
\]
ring operations, where the implied constants depend on the fixed $q$.
For integers with explicitly bounded entry bits there is a polynomial bit overhead in those lengths and in $d$ and $\log(2m)$.
For $q$ supplied sums of at most $N$ partition products, one expands into at most $N^{q}$ such contractions.
In particular $\beta_4=4/9+(5/27)\log_2 7<0.965$.
The same geometry yields a symbolic circuit for the coefficientwise product, by assigning each physical output variable to one matrix.
The constructions of \cref{sec:src:11} that are based on free triples and allow large scopes give this symbolic result also at their stated margins, without bounds on the heights of the expanded scalars.
\end{proposition}

\begin{proof}
The idea is to split the groups into three classes such that every factor avoids one class.
A factor then depends on two classes only and can be placed in one of three matrices that are indexed by pairs of classes, and the sum over all labels becomes the trace of a product of three matrices.
Such a split need not exist for all groups.
A random colouring produces it for most groups, the labels of the other groups are enumerated, and the colouring is made deterministic by conditional expectations.

Call the factors of the $q$ products blocks.
Independently assign to every supplied block a forbidden colour out of three colours.
Each physical group has $q$ incident blocks, one from each product.
A colour is available for the group if none of these blocks forbids it.
For each group choose a uniform available colour by means of a separate uniform tie permutation: the group has its own uniformly random order of the three colours and takes the first available colour in this order.
Mark the group bad if no colour is available.
A group is bad when its $q$ blocks forbid all three colours.
By inclusion and exclusion this has probability $1-3(2/3)^{q}+3(1/3)^{q}$, so a group is good with probability $\gamma_q$, and by symmetry it gets each colour with probability $\gamma_q/3$.
Let $C_1,C_2,C_3$ be the sets of good groups of the three colours and $C_0$ the set of bad groups.
The indicators of two groups that share no block are independent, and each group shares a block with at most $q(h-1)$ others.
Each of the four sizes $\abs{C_j}$ therefore has variance at most $d(1+qh)$, and the expected sum of the four squared deviations of the sizes from their means is at most $4d(1+qh)$.
Conditional expectations find colour sets with this bound.
We fix the forbidden colours and the tie permutations one after another, each time choosing a value that does not increase the conditional expectation of the sum of squared deviations.
This expectation is a sum over pairs of indicators.
Any pair of indicators depends on at most $2q$ block choices and two tie permutations, so its conditional expectation uses a fixed number of explicit alternatives.
In the colouring that results, every size differs from its mean by at most $2\sqrt{d(1+qh)}$.

Enumerate the labels of the bad groups.
For a fixed assignment of these labels, every block becomes a table in the labels of its good groups, its conditioned factor.
Each block misses one good colour, its forbidden one, since no group in its scope received that colour.
Assign the conditioned factor to a matrix on the other two colours.
The matrix $A_{12}$ has its rows indexed by the labels of $C_1$ and its columns by the labels of $C_2$, its entries are the products of the conditioned factors assigned to it, and $A_{23}$ and $A_{31}$ are formed in the same way.
The sum of the product of all blocks over the labels of the good groups is the trace of $A_{12}A_{23}A_{31}$.
We contract the three matrices by Strassen's algorithm and a trace pairing: after padding to a common side, two of them are multiplied and the product is paired with the third entry by entry.
Summing over the assignments of the bad labels gives the required number.
The exponent of $m$ in the cost is the number of bad groups plus $\omega_0$ times the size of the largest good class, and
\[
\abs{C_0}+\omega_0\max_{1\le j\le 3}\abs{C_j}\le(1-\gamma_q)\,d+\omega_0\gamma_q\,d/3+2(1+\omega_0)\sqrt{d(1+qh)}=\beta_qd+O\bigl(\sqrt{qdh}+1\bigr).
\]
Reading the tables of the blocks costs at most $qd\,m^{h}$ operations.
This proves the scalar result.
The bit overhead for integers is polynomial, because the entries of the matrices are products of at most $qd$ table entries, the sums have boundedly many terms at each level, and the multiplication depth of the recursion is logarithmic.

For the symbolic circuit, assign each output variable once to one incident pair matrix.
That is, for a good group $i$ choose one of the two matrices whose index sets involve the class of $i$, and multiply the entries of this matrix by the variable $x_{i,u_i}$ of the label of $i$.
Multiply the trace by the monomial of the fixed bad labels and sum over the bad assignments.
Every variable is inserted once, so this gives an ordinary circuit over the polynomial ring, as in the proof of \cref{src:7.3}.
The identical argument on the ownership of variables works with the three disjoint chunks of equal size in the proof of the contraction based on free triples in \cref{sec:src:11.3}.
In the symbolic case the integer scalar circuits of the entries are used directly as leaf coefficients, and no valuation of their expanded sizes is required.
\end{proof}

\subsection{Integer repairs of a product identity}\label{loc:S17:repair}

We come to the certificate itself.
Let $U$ and $V$ be libraries and let $M\ge 2$.
Let $a$ and $b$ be fixed vectors of residues modulo $M$, with one coordinate for each column of $U$, respectively of $V$.
They define two arrays modulo $M$, the operands $Ua$ and $Vb$, and the identity to be certified is
\[
(Ua)\odot(Vb)=0\pmod M,
\]
where $\odot$ is the coefficientwise product.
Identities of this shape are what remains to be proved when the gates of a Boolean circuit are verified over a finite field: by \cref{src:19.3} the check of a product gate reduces to two such annihilations.
Over the integers a product identity can be verified by a sum of squares, as in \cref{sec:src:5.11}.
Modulo $M$ this is not available, as \cref{sec:src:7.1} explains.
The certificate studied here moves the question back to the integers by a choice of lifts.

\begin{definition}\label{src:12.4:def1}
A repair of the identity above is a pair of integer vectors $a'$ and $b'$, congruent to $a$ and $b$ modulo $M$, such that the integer coefficientwise product vanishes:
\[
(Ua')[u]\cdot(Vb')[u]=0\qquad\text{for every label tuple }u .
\]
We also call it a literal repair, because the product is required to vanish as an array of integers, and a repair of coefficients only, because the libraries with all their local factor tables stay fixed and only the coordinate vectors change.
When only $a'$ is sought and the second operand is a fixed integer array, we speak of a repair on one side; otherwise of a simultaneous repair.
\end{definition}

A repair proves the identity modulo $M$ by reduction.
The requirement is intentionally stronger than the modular identity, and an identity may hold modulo $M$ without having a repair in the given libraries, as \cref{src:12.4:ex1} shows.
The reason for asking so much is that the vanishing of an integer array can be verified by positivity.
When several identities are to be certified, for instance one for each gate, each of these obligations may use its own lifts of the same residues.
The congruences to the given source residues must then be checked for every one of them.

The next theorem says that a repair on one side can be found by linear algebra, that a simultaneous repair can be taken small whenever one exists, and that a proposed repair is verified by one sum of squares of order four.

\begin{theorem}\label{src:12.6}
Let $U$ and $V$ be libraries with residue vectors $a$ and $b$ modulo $M$, as above.
\begin{enumerate}[label=(\roman*)]
\item Fix an integer vector $b$ in its residue class, so that $B=Vb$ is a fixed integer array.
An integer vector $a'$ congruent to $a$ with $(Ua')\odot B=0$ can be found, or its nonexistence certified, by exact linear equations.
The running time consists of polynomially many contractions of order four as in \cref{src:12.5} and of integer linear algebra on numbers of polynomial bit length, with the entry bits of the factors charged.
\item For simultaneous repair write $R$ for the maximum of the two library widths and $1$, and assume that every entry of the full matrices $U$ and $V$, whose rows are given only implicitly, has at most $H$ bits.
Whenever any integer repair exists, there is one in which every coordinate has $O\bigl(R(H+\log(R+2))+\log(M+2)\bigr)$ bits.
\item A verifier of such a repair checks the congruences and computes the exact nonnegative integer
\[
\sum_u\bigl((Ua')[u]\,(Vb')[u]\bigr)^{2},
\]
and it accepts when this integer is zero.
It is sound on every input, and it is complete on the class of inputs that admit a repair, without an additional promise on the height of the witness.
For $h=o(d)$ it uses a fixed saving in the exponent of the alphabet, with a polynomial factor in the number of terms and with the charged bit heights.
The contraction for four partitions of \cref{sec:src:11.3}, which is based on free triples, also gives a fixed saving for $h\le(3/4-\xi)d$.
\end{enumerate}
No statement of general modular completeness is made.
\end{theorem}

The last sentence means that we do not claim that every product identity that holds modulo $M$ has a repair.

\begin{proof}
For (i), write $U_i$ for the columns of $U$ and compute the matrix $G$ with entries
\[
G_{ij}=\sum_uB[u]^{2}\,U_i[u]\,U_j[u]
\]
by contractions of four copies.
Since $B$ is a combination of the columns of $V$, every entry is a combination of sums over $u$ of products of two columns of $V$ and two columns of $U$, and \cref{src:12.5} with $q=4$ computes these.
For a rational vector $w$ we have
\[
w^{T}Gw=\sum_uB[u]^{2}\,(Uw)[u]^{2}.
\]
The matrix $G$ is symmetric and positive semidefinite, so $Gw=0$ holds if and only if $w^{T}Gw=0$, that is, if and only if $B[u]\,(Uw)[u]=0$ for every $u$.
So $Gw=0$ expresses the vanishing of the product $(Uw)\odot B$.
We therefore solve $G(a+Mz)=0$ over the integers, where $a$ is an integer representative of the given residues.
First we require that $Ga$ is divisible by $M$ entry by entry; if it is not, no repair exists.
Then we apply a solver based on the Smith or Hermite normal form, working with numbers of polynomial bit length, to the system $Gz=-Ga/M$.
It returns an integer solution or certifies that there is none.
No prime factorization is involved.
The height of $G$ is polynomial in $d$, $H$, $\log m$, the widths and the given coefficient bits.
This is an exact test of feasibility for the fixed integer lifts.
It does not infer anything from the rank of a Gram matrix modulo $M$.

For (ii), let $a'$ and $b'$ form a repair.
Let $S_1$ be the set of label tuples at which the first integer factor $(Ua')[u]$ vanishes, and $S_2$ the set at which the second factor $(Vb')[u]$ vanishes.
These two sets of rows cover the coefficient grid.
In $S_1$ select rows of $U$ that form a basis over $\Q$ of the span of all rows of $U$ in $S_1$; these are at most $R$ rows of the library itself.
Any vector that is killed by the basis rows is killed by all rows in $S_1$, since these are rational combinations of the basis rows.
Do the same in $S_2$ with the library $V$.
It suffices to show that a solution of the equations of the basis rows with the required residues can be chosen small.

Consider then a consistent homogeneous integer linear system of rank $s\le R$ with required residues modulo $M$, whose coefficients have at most $H$ bits.
Choose independent rows and, in them, $s$ pivot columns that carry a nonsingular $s\times s$ minor, of determinant $D\neq 0$.
The other coordinates are free.
Take an existing solution, reduce its free coordinates to the interval $[0,M\abs{D}-1]$ by subtracting multiples of $MD$, and solve for the pivot coordinates by the adjugate of the minor.
The changes in the pivot coordinates are integral multiples of $M$, because the changes of the free coordinates were multiples of $MD$ and the division by $D$ in the solution formula removes only the factor $D$.
So the new vector is an integer solution with the required residues.
The rows that depend on the chosen ones are satisfied as well, since they follow over $\Q$.
A determinant of order $s$ with entries of at most $H$ bits is at most $s!\,2^{sH}$ in absolute value, and the entries of the adjugate are bounded in the same way.
These bounds give the claimed bit lengths for the free and for the pivot coordinates.
The case of rank zero is immediate.
Apply this to both chosen row systems.
The resulting vectors have the required residues, the first operand vanishes on $S_1$ and the second on $S_2$, so they form a repair.
The selection of row bases is an existence argument for honest witnesses.
It is not a claimed deterministic search through all sets of rows.

For (iii), the verifier checks the congruences and expands the displayed sum into contractions of four copies, which \cref{src:12.5} computes.
The sum consists of squares of integers, so it is zero if and only if the integer product vanishes at every label tuple.
Congruence and this positivity thus verify the integer annihilation directly, regardless of the proposed witness rows and of dependencies among the terms of the lists.
By (ii) an input that admits a repair has a witness of polynomial bit length, which gives completeness on such inputs without a promise on heights.
For $h=o(d)$ the exponent of \cref{src:12.5} with $q=4$ is $\beta_4d+o(d)$ with $\beta_4<0.965$, and for $h\le(3/4-\xi)d$ the contraction for four partitions in \cref{sec:src:11.3} applies.
This establishes the exact verifier with the specified resources.
\end{proof}

\begin{remark}\label{src:12.4:rem1}
There is also an exact quotient identity.
Let $a$ and $b$ be integer representatives of the residues.
If $a'=a+Mx$ and $b'=b+My$ is a valid repair, then coefficientwise
\[
(Ua)\odot(Vb)/M=-(Ux)\odot(Vb)-(Ua')\odot(Vy).
\]
This follows by subtracting the repaired product, which is zero:
\[
(Ua)\odot(Vb)-(Ua')\odot(Vb')=\bigl(U(a-a')\bigr)\odot(Vb)+(Ua')\odot\bigl(V(b-b')\bigr).
\]
There is no division in the expression on the right of the quotient identity.
The symbolic part of \cref{src:12.5}, together with the contraction for two partitions based on free triples in \cref{sec:src:11}, constructs an ordinary integer coefficient circuit for this quotient at subdense cost, that is, with a fixed saving in the exponent of the number $m^{d}$ of coefficients, whenever the original scopes have a fixed admissible margin.
The scopes of the input may cross arbitrarily.
This applies once the integer certificate is available.
It does not prove general feasibility, and it gives no deterministic search for simultaneous repairs.
For the numerical search and for the verification, the expanded bit heights that are used in the computation of the moments remain charged.
\end{remark}

\subsection{Hardness of simultaneous repair}\label{loc:S17:hard}

\Cref{src:12.6} finds a repair on one side and verifies a repair on both sides, but it does not say how to find a simultaneous repair.
The next theorem shows that this is hard in general.
Deciding whether a simultaneous repair exists is $\NP$-complete, already for the modulus $2$ and for libraries of a very simple kind.
The hardness belongs to this particular form of certificate.
In all instances that the reduction produces the product identity holds modulo $2$, so the identity itself is not what is hard to decide.

\begin{theorem}\label{src:12.7}
For explicitly supplied integer libraries $U=V=W$ with entries $0$ and $1$, deciding the existence of a simultaneous integer repair at modulus $2$ is $\NP$-complete.
This holds even when the product of the two operand tables over the field $\F_2$ is identically zero and the columns of $W$ are independent modulo $2$.
The domain may be a Boolean assignment grid whose size is a power of two, with each column a partition product all of whose factors have a single group as scope, and with the column of ones and the columns of the input bits included in the library and free to change by arbitrary multiples of $2$.
The operands can be Boolean values in a gate relation of polynomial size.
This is a hardness theorem about a specified representation of repairs.
It is not about deciding the modular product identity, which is already true.
\end{theorem}

\begin{proof}
A repair requires, at every row $w$ of the library, that one of two integer linear forms vanishes: the value $w\cdot a'$ of the first operand or the value $w\cdot b'$ of the second.
This is a disjunction, and the prescribed parities allow us to switch one side of it off, because an odd value is never zero.
The proof writes an instance of 3-SAT as a system of equations, each of which says that a form in one family of unknowns times a form in a second family is zero.
It realizes the equations by the rows of a matrix with entries $0$ and $1$.
It also shows that the constraints cannot be bypassed when the column of ones and the columns of the input bits are added to the library, with coefficients that are free among the even integers.

We reduce from classical 3-SAT.
Use two disjoint families of integer unknowns, called A and B.
Family A has an anchor $a_0$, required to be odd, and an unknown $a_v$, required to be even, for every bit $v$; the bits are the variables of the formula and two fresh slack bits for each clause.
Family B has the corresponding unknowns $b_0$ and $b_v$.
For each bit require
\[
a_v\,(b_v-2b_0)=0,\qquad (a_v-2a_0)\,b_v=0 .
\]
The anchors are odd and therefore nonzero.
If $a_v=0$ the second equation gives $b_v=0$.
If $a_v\neq 0$ the first gives $b_v=2b_0\neq 0$, and then the second gives $a_v=2a_0$.
So the pair $(a_v,b_v)$ must be $(0,0)$ or $(2a_0,2b_0)$, and we read these two values as false and true.
For a clause, take the form $\ell$ of each literal to be $a_v$ for the literal $v$ and $2a_0-a_v$ for its negation, so that $\ell=2a_0$ when the literal is true and $\ell=0$ when it is false.
With $s$ and $t$ the two slack bits of the clause, add
\[
(\ell_1+\ell_2+\ell_3-2a_0-a_s-a_t)\,b_0=0 .
\]
Since $b_0\neq 0$, this says that the number of true literals equals one plus the number of true slack bits.
With the two slack pairs free, it is equivalent to at least one true literal.
All the constraints hold modulo $2$ at the specified residues, independently of satisfiability, because in each of them one of the two forms is even.

A row of a library with entries $0$ and $1$ can only express a sum of distinct unknowns, so signs and repeated coefficients are replaced by distinct copies of the unknowns.
A negative copy of an unknown $x$ of family A is a new unknown $x^{-}$ of the same family and parity that obeys $x+x^{-}=0$.
This equation is imposed in the form $(x+x^{-})\,b_0=0$, that is, multiplied by the nonzero anchor of the other side.
A further copy equal to $x$ obeys the analogous equation $(x'+x^{-})\,b_0=0$ with a negative master $x^{-}$.
Copies in family B are made with the anchor $a_0$.
We also introduce two distinct positive copies of each anchor, $a_1,a_2$ of $a_0$ and $b_1,b_2$ of $b_0$.
After every negative or repeated occurrence of an unknown has been replaced by a copy of its own, all equations are products of two linear forms with coefficients $0$ and $1$, one form on each side.
For instance $b_v-2b_0$ becomes the sum of $b_v$ and two different negative copies of $b_0$.
One form of each equation is still even at the prescribed parities, so every congruence modulo $2$ remains true.
The transformation has polynomial size and preserves feasibility in both directions.

Make one common library $W$ with a column for each unknown of both families.
Give the first operand the prescribed parities as residues on the columns of family A and the residue zero on the entire family B, and conversely for the second operand.
An integer vector $a'$ in the class of the first residue vector then carries a value of the right parity for every unknown of family A, and it has even coordinates on the columns of family B.
We call these coordinates inactive, and likewise for $b'$ on the columns of family A.
For a column $i$ we write $a_i$ and $b_i$ for the coordinates of $a'$ and $b'$ at $i$.
For example $b_{a_0}$ is the inactive coordinate of the second operand at the column of the anchor $a_0$.
A row $w$ of $W$ imposes the condition $(w\cdot a')\,(w\cdot b')=0$, and there are three kinds of rows.
A disjunctive constraint, that is, one of the equations, is one main row of $W$ with ones at the unknowns of its two forms.
Every column $i$ has a private row $e_i$.
Every even column $i$ of family A has a mixed row $e_i+e_{a_0}$, and every even column of family B has the corresponding row with $b_0$.

Assume for the moment that there are no further columns.
The private row of an odd column $i$ of family A gives the first operand the odd value $a_i$, so it forces the inactive coordinate $b_i$ to be zero; in particular $b_{a_0}=0$.
The mixed row of an even column $i$ of family A gives the first operand the odd value $a_i+a_{a_0}$, so it forces $b_i+b_{a_0}=0$, and hence $b_i=0$.
So all inactive coordinates of the second operand vanish, and symmetrically all inactive coordinates of the first operand vanish.
On a main row the two operand values are now the two forms of its equation, each evaluated in its own family, so the main rows enforce exactly the intended system of constraints.
All private and mixed rows satisfy the identity modulo $2$, since the second residue vector vanishes on family A and the first on family B.
Conversely a satisfying truth assignment supplies a repair with small integers, in which the inactive coordinates are zero.

It remains to insert the column of ones and the columns of all input bits, which we call canonical; the columns of the unknowns are noncanonical.
Choose a Boolean cube of labels of dimension $n_0=O(\log N_0)$, large enough for the following, where $N_0$ bounds the polynomial number of rows constructed so far.
The rows of the library are now indexed by the points $u$ of the cube.
The row at $u$ has the entry $1$ in the column of ones and the entry $u_k$ in the column of the $k$th input bit, and its noncanonical part is specified as follows.
Reserve three disjoint Hamming balls of radius one about three centres of mutual distances at least three, for example the point $0$, the point with ones in the first three coordinates, and the point with ones in the next three coordinates.
Each ball has $n_0+1$ points, and these span the cube affinely over both $\Q$ and $\F_2$: an affine function of the bits that vanishes on a ball is zero.
On every point of the first ball put the same noncanonical row $e_{a_0}$, on the second ball $e_{b_0}$, and on the third ball the zero row.
At three further distinct labels put $e_{a_1}$, $e_{a_2}$ and $e_{a_0}+e_{a_1}+e_{a_2}$, where $a_1$ and $a_2$ are the odd positive copies of the anchor in family A, and use the analogous rows for family B.
Allocate the earlier main, private and mixed rows to other labels, and pad the unused labels with zeros in the noncanonical columns.
The canonical columns get the residue zero for both operands.

Call the coordinates of an operand at the canonical columns its affine coefficients, and let $b_J$ denote the coordinate of the second operand at the column of ones, its constant coefficient.
On every point of the first ball the first operand is odd, even after its affine coefficients are changed by even integers, because its value is an even affine part plus the odd number $a_{a_0}$.
Hence the second operand vanishes throughout the ball.
Its value there is its affine part plus its inactive coefficient $b_{a_0}$, and the ball spans affinely.
So all bit coefficients of the second operand are zero and $b_{a_0}=-b_J$.
At the two copy rows the first operand is odd as well, which forces $b_{a_1}=b_{a_2}=-b_J$.
At the triple row the first operand is odd, being an even number plus three odd numbers, and so the second operand vanishes there, which reads $b_J-3b_J=0$ over $\Z$, that is, $b_J=0$.
Symmetrically all affine coefficients of the first operand vanish.
The private and mixed rows then force the remaining inactive coordinates to vanish, as before.
Thus allowing arbitrary even changes of the canonical columns does not bypass the constraints.
Conversely the repairs that come from a satisfying assignment use zero affine coefficients, and at each inserted row one of their two operand values is zero.

Independence of the columns modulo $2$ follows by restricting a dependence to the third ball, where the noncanonical part is zero.
The dependence becomes an affine function that vanishes on an affinely spanning set, which kills all affine coefficients.
Restricting next to the private rows kills every noncanonical coefficient.
All the inserted rows preserve the identity modulo $2$ by their pattern of residues: the canonical residues are zero, and a row whose noncanonical part lies in one family gives the operand of the other family the residue zero.

These columns fit the model of partition products.
Represent each column as one table on a group of alphabet $2^{n_0}$, whose labels are the points of the cube, times factors identically equal to one on any other groups, so that every factor has a single group as its scope.
The canonical columns of the input bits of those other groups are separated in the same way.
The additional label coordinates vary arbitrarily, and the argument with the affinely spanning ball still forces their coefficients to vanish.
The grid can be kept of polynomial size by taking a fixed number of native groups.
The outputs over the field, that is, the two operands modulo $2$, are Boolean table functions with disjoint supports, given by explicit lookup circuits of polynomial size.
If they are $A$ and $D$, the gate $A\wedge(1-D)$ has the true output $A$, and one of the annihilations that verify this gate, as in \cref{src:19.3}, is the identity $A\odot D=0$.
This is a local relation between Boolean tables of the kind that occurs at a gate.
Adding other gates and allowing new libraries of terms can make the representation easier.
Membership in $\NP$ follows from the small witnesses of \cref{src:12.6} and from checking the explicit rows.
The reduction proves the claimed hardness for the fixed library.
\end{proof}

Hardness of the search is one limitation.
A second one is that a repair need not exist at all, even for a very natural library.
The following example is a completeness obstruction of this kind, and it also shows how a different representation avoids it.

\begin{example}\label{src:12.4:ex1}
Use only the affine bit library $1,X_1,\dots,X_n$ on the Boolean cube, over characteristic two.
Let $A$ be the parity of the $n$ bits and $D$ its complement.
Their supports over the field are disjoint, so $A\odot D=0$ modulo $2$.
Integer lifts of $A$ and $D$ in this library that are congruent in their coefficients are affine forms, and all their slopes, the coefficients of the $X_k$, are odd.
Among the indices choose a set of at least $n/2$ on which the product of the two slopes has the same sign.
Starting from the point at which the first affine form is smallest in these bits, change these bits one at a time in the direction that increases the first form, leaving all other bits fixed.
Along this chain of points the two integer forms are strictly monotone; the second one possibly decreases.
Each form hits zero at most once.
For $n\ge 3$ the chain has at least three points, so at one of them both forms are nonzero, and no simultaneous integral annihilation exists.

More strongly, each of the two sequences of values has at most $2K+1$ points of magnitude at most $K$.
Taking $K$ to be a sufficiently small constant multiple of $n$, some point of the chain has both values of magnitude greater than $K$, which gives a product of magnitude $\Omega(n^{2})$.
Thus a bounded amplitude of the lifted product is not automatic in this representation.

Other representations escape the obstruction.
The exact integer parity on the union of two disjoint blocks of bits is $P+Q-2PQ$, where $P$ and $Q$ are the integer parities of the blocks, and applied recursively this gives a small expansion into products for a fixed number of blocks.
\end{example}

\begin{remark}\label{src:12.4:rem2}
Neither \cref{src:12.4:ex1} nor \cref{src:12.7} disproves the existential possibility of choosing better honest source representations in the unrestricted transfer from such certificates to lower bounds, which is discussed in \cref{sec:src:19.3,sec:src:21.10}.
Both statements concern a specified representation.
\end{remark}

\part{Lower bounds obtained from the algorithms}\label{part:IV}
\section{Short algebraic descriptions and the time hierarchy}\label{sec:src:16}

The earlier parts of this paper built deterministic algorithms of one kind.
The input is a small arithmetic circuit that describes an array of exponentially many coefficients, and the algorithm checks a fact about the array in time below the length of the array.
In particular, \cref{src:5.15} computes exact moments of the coefficient arrays of typed integer circuits, and \cref{src:5.18} uses such moments to verify coefficientwise products without expanding the arrays.
With this section we begin the last part of the paper, in which such algorithms are turned into lower bounds.
The lower bounds of this section are unconditional, and they hold for restricted models of computation over the integers.

The route from a fast verifier to a lower bound is the following.
Consider a nondeterministic computation that takes a million steps.
Its accepting transcript may contain a million pieces of information that look independent.
Suppose, however, that the transcript, written as a table of zeros and ones, had an unexpectedly short algebraic description, for instance a small arithmetic circuit whose coefficients are the entries of the table.
A nondeterministic machine could then guess the description in place of the transcript.
If it can also check the description without writing out the transcript, it decides acceptance faster than the original computation.

For a language protected by the nondeterministic time hierarchy theorem \cite{Zak83} this is a contradiction.
Such a language is decided within some time bound and within no substantially smaller one.
So for infinitely many inputs no accepting transcript can have a description that is both short and quick to check.
The hard object of this section is therefore an accepting witness of a computational problem that cannot be sped up, and no counting over all circuits enters its choice.
A short algebraic description of any accepting witness, even one found by luck, would already give the faster nondeterministic algorithm.
The idea of deriving lower bounds from algorithms that beat exhaustive search is due to Williams \cite{Wil13}.
We apply it to witnesses in place of circuits, and we work over the integers because exact verification needs no hypothesis there.
For an integer table $F$ the quadratic sum $\sum_uF[u](F[u]-1)$ is nonnegative and vanishes only on Boolean tables, and the verifier computes such sums with fast matrix multiplication.

There are two difficulties.
Firstly, the ordinary tableau of a computation that runs for $T$ steps has about $T^2$ entries, one for each pair of a time step and a tape cell.
Our verifier saves only a small fixed power of the length of the table that it checks, and such a saving does not make up for the square.
We need an encoding whose table is longer than the running time by a polylogarithmic factor only, and \cref{src:16.4} provides one.
Secondly, the description that we want to rule out may be a sum of many terms.
Each term may split the coordinates of the witness in its own way, and the terms may cancel one another.
A proof that one matrix flattening of the table has large rank says nothing about such a sum.
We need a consistency test for the whole sum which is computed without expanding the sum into its exponentially long table.
\Cref{src:16.7} gives such a test.
It evaluates two quadratic expressions on the described table: the constraint system of \cref{src:16.4}, and a second expression that vanishes on an integer table only if every entry is zero or one.

With the encoding and the verifier in hand, the hierarchy theorem yields lower bounds for several models.
\Cref{src:16.10} concerns sums of products of integer tables in which different products split the coordinates differently.
\Cref{src:16.11} concerns syntactically multilinear integer circuits, and the bound is exponential in the number of variables.
\Cref{src:16.12} concerns integer circuits of arbitrary shape that compute a polynomial of fixed degree $d$, and the exponent of the polynomial lower bound grows linearly with $d$.
\Cref{src:16.13} treats circuits whose leaves are all variables, \cref{src:16.14} integer algebraic branching programs, and \cref{src:16.16} determinantal representations by integer matrices.

In all but one of these results the resource combines a count, such as the number of gates, with the bit length of the integers that the description carries.
For a circuit this bit length is the height of its scalars, by which we mean the bit length of the constant terms at the gates.
The distinction between the size of a circuit and the height of its constants matters throughout: a circuit with few gates can produce an integer with exponentially many digits by repeated squaring, and the verifier has to pay for the digits.
Only for circuits without scalar leaves do we bound the number of gates alone.
The hard polynomials have accepting witnesses as coefficient tables, and these tables are computable in exponential time with an $\NP$ oracle.
We do not identify the witnesses with the permanent, and we do not claim that they belong to $\VNP$; \cref{sec:src:16.7} collects the limits of the method.

\subsection{The hierarchy theorem and the machine models}\label{sec:src:16.1}

We import two classical facts and state them together with their machine models, because the models have to match.
The hierarchy theorem protects a language against multitape Turing machines, whereas our verifier is written for a random-access machine.
A fast verifier in the wrong model would not lead to the contradiction we want.
The second fact carries a random-access computation over to a multitape machine at small cost.

\begin{theorem}[{\cite{Zak83,Wil13}}]\label{src:16.1}
Let $f$ and $g$ be time-constructible time bounds with $f(n+1)=o(g(n))$.
Then there is a unary language in $\NTIME(g(n))\setminus\NTIME(f(n))$.
Here the classes are defined by nondeterministic multitape Turing machines.
\end{theorem}

This is the unary form of \v{Z}\'ak's hierarchy theorem.

\begin{theorem}[{\cite{GS89}; \cite[Theorem~2.2]{Wil13}}]\label{src:16.2}
A nondeterministic random-access computation of time $t\ge n$ in the bit-cost model, with addresses of logarithmic length and with operations broken into steps on polylogarithmically many bits, can be simulated by a nondeterministic multitape Turing machine in time $t\log^{O(1)}t$.
\end{theorem}

The idea behind \cref{src:16.2} is used again in the next subsection, so we recall it.
The multitape machine guesses the history of memory accesses of the random-access computation in the order in which they happen, and it checks each computation step by itself.
It then sorts the records of the history by address and, for equal addresses, by time.
In the sorted list every read stands next to the most recent write to the same address, so one pass checks that each read sees the most recent write.
A merge sort on a multitape machine has only polylogarithmic overhead on such a transcript.
The same idea can be built into an algebraic witness itself.
For this the sorting must be expressed by constraints of a special product form, and that requires a routing mechanism, which we describe next.

\subsection{Quadratic product systems and the encoding of a computation}\label{sec:src:16.2}

We now encode the accepting computations of a nondeterministic machine as the zeros of a short quadratic expression in a table $w$ of zeros and ones.
Two requirements shape the encoding.
The table may be only slightly longer than the running time, because the verifier of \cref{sec:src:16.3} saves little.
And the expression must be made of pieces that the verifier can apply to a product $g(u_I)h(u_{I^c})$ one factor at a time, for every way of splitting the coordinates of the index $u$ into a set $I$ and its complement.
A Kronecker product of small matrices, one for each bit of the index, acts in this way on every such product, and it is the only kind of matrix that we allow.

Let $U=\{0,1\}^{\nu}$ and $N=2^{\nu}$.
A table is an integer function on $U$; it is Boolean if its values are zero and one.
Matrix entries and table coordinates are indexed by $U$.
For a table $w$, a matrix $\rho$ and a vector $\lambda$ we write
\[
\langle w,\rho w\rangle=\sum_{u,u'\in U}w(u)\,\rho[u,u']\,w(u'),
\qquad
\langle w,\lambda\rangle=\sum_{u\in U}w(u)\lambda(u).
\]

\begin{definition}\label{src:16.2:def1}
A bit-product matrix is a Kronecker product of $\nu$ matrices of size $2\times 2$ with entries zero and one, one factor for each bit of the index.
A bit-product vector is, in the same way, a Kronecker product of $\nu$ vectors of length two with entries zero and one.
A quadratic product system is a function of the form
\begin{equation}\label{eq:src:16.1}
Q(w)=\sum_{j=1}^{J}c_j\langle w,\rho_j w\rangle+\sum_{j=1}^{J}e_j\langle w,\lambda_j\rangle+q_0,
\end{equation}
where each $\rho_j$ is a bit-product matrix, each $\lambda_j$ is a bit-product vector, the $c_j$ and $e_j$ are integers of absolute value at most two, and $q_0$ is an integer with $\abs{q_0}\le N$.
Zero terms pad either list, so that both lists have the same length $J$, which we call the length of the system.
The system is admissible if $Q(w)\ge 0$ for every Boolean table $w$.
\end{definition}

Two examples of bit-product matrices are used below.
The first is the matrix of the relation which requires $u$ and $u'$ to be equal on every coordinate except one; its factors are identity matrices, apart from one all-ones matrix at the exceptional coordinate.
The second is the permutation matrix of the map $u\mapsto u\oplus\mu$, the bitwise XOR with a fixed mask $\mu\in U$; its factor at a coordinate is the identity matrix where $\mu$ has a zero and the matrix that exchanges the two basis vectors where $\mu$ has a one.

There may be exponentially many elementary constraints encoded in the short expression \eqref{eq:src:16.1}.
For instance, let $\rho$ be the permutation matrix of a mask $\mu\neq 0$.
For a Boolean table $w$ the number $\langle w,\rho w\rangle=\sum_{u}w(u)w(u\oplus\mu)$ is nonnegative, and it is zero if and only if no index $u$ has $w(u)=w(u\oplus\mu)=1$.
This single term imposes one condition for each of the $N/2$ pairs $\{u,u\oplus\mu\}$.

The encoding has to sort a list of records, and the permutation that sorts it is not known to the verifier.
We let the witness choose the permutation, and a switch network lets us check the choice by local constraints.
Take $2^a$ wires, numbered by the integers $0\le i<2^a$, each carrying one record.
A layer of switches with pairing bit $\pi$ pairs wire $i$ with wire $i\oplus 2^{\pi}$, the wire whose number differs from $i$ in bit $\pi$ only.
Each pair has a switch with two settings: the two records are exchanged, or both stay.
A switch network is a sequence of such layers, applied one after the other.
The next lemma says that $2a-1$ layers, with a suitable order of the pairing bits, realize every permutation.

\begin{lemma}\label{src:16.3}
For $2^a$ wires, the switch network whose successive pairing bits are
\[
a-1,\ a-2,\ \dots,\ 0,\ 1,\ \dots,\ a-1
\]
realizes every permutation of the wires by selecting whether each pair exchanges its records.
\end{lemma}

\begin{proof}
We use induction on $a$.
The case $a=1$ is one switch on two wires, which realizes both permutations.

Let $a\ge 2$ and fix a permutation; it prescribes an output wire for the record on each input wire.
The first and the last layer both have pairing bit $a-1$, so both pair wire $i$ with wire $i\oplus 2^{a-1}$.
Collapse each pair joined by the first layer and each pair joined by the last layer to a vertex of a bipartite multigraph: the pairs of the first layer, which we call input pairs, form one side, and the pairs of the last layer, the output pairs, form the other side.
The permutation gives one edge for each record, from the input pair that contains its input wire to the output pair that contains its output wire.
A pair consists of two wires, so every vertex has degree two.
The multigraph is therefore a disjoint union of cycles, and each cycle has even length because the multigraph is bipartite.
A cycle with two edges consists of two parallel edges, and the argument allows this.
Colour the edges of each cycle alternately with two colours.
Then the two edges at any vertex have different colours.

Call the wires whose bit $a-1$ is zero the lower half and the other wires the upper half.
Every pair of the first or of the last layer has one wire in each half.
Set the switches of the first layer so that, in each input pair, the record of the first colour goes into the lower half and the record of the second colour into the upper half.
The two records that have to end in a given output pair also have different colours.
So it suffices to bring the one of the first colour to the wire of that pair in the lower half and the other one to the wire in the upper half; the switch of the last layer then sends both to their prescribed outputs.

What remains is to move the records of the first colour within the lower half, and those of the second colour within the upper half, from their positions after the first layer to the positions required before the last layer.
The restriction of each colour is a permutation of its half, because every input pair sends one record into each half and every output pair receives one record from each half.
The middle layers have the pairing bits $a-2,\dots,0,\dots,a-2$.
They never pair a wire of the lower half with a wire of the upper half, and on each half they form the network of the lemma for $2^{a-1}$ wires.
By induction they realize both permutations.
\end{proof}

We can now state the encoding.
The theorem reduces the question whether a machine accepts a unary input to the question whether a short admissible system has a Boolean zero.
The table has $2^{\nu}$ entries and the running time is of order $2^{\nu}/\nu^5$, so the table is longer than the computation only by a factor polynomial in $\nu$, which is polylogarithmic in the running time.

\begin{theorem}\label{src:16.4}
Let $M$ be a fixed nondeterministic multitape Turing machine that decides a unary language $L$ in time $O(2^{\nu(n)}/\nu(n)^5)$, where $\nu(n)=a_0n$ for a fixed positive integer $a_0$.
There is a deterministic algorithm, polynomial in $n$, which constructs for every sufficiently large $n$ an admissible quadratic product system $Q_n$ on $\{0,1\}^{\nu(n)}$, of length $\nu(n)^{O(1)}$, such that
\begin{equation}\label{eq:src:16.2}
1^n\in L\quad\Longleftrightarrow\quad\exists\, w\in\{0,1\}^{2^{\nu(n)}}\ \ Q_n(w)=0.
\end{equation}
Every elementary nonnegative constraint used to construct $Q_n$ involves only a bounded number of witness entries, with the bound depending on the fixed machine.
\end{theorem}

A tableau stores the whole content of the tapes at every time step.
The construction below stores just one record for each tape and each time step: where the head was, what it read and what it wrote.
Whether the reads are correct then becomes a question about records that are far apart in time.
Imagine a head that visits the positions $4,5,4,3,4$ at the times $1$ through $5$.
The three visits to position $4$ must agree on the intervening writes, even though they are separated in time.
Sorting the records by position and then by time yields the pairs $(3,4),(4,1),(4,3),(4,5),(5,2)$, in which the visits to one position stand next to each other in the order of time.
The entire memory history of a tape can now be checked by comparisons between consecutive records.
The witness contains the records in the order of time, the sorted list, and the switch settings of a network of \cref{src:16.3} that carries the first list to the second.
The witness thus asserts that the list has been sorted, and local constraints check the assertion, so that the eventual verifier never has to sort the full table.

\begin{proof}
The witness is a table of cells.
A cell is indexed by a layer $\ell$, a wire $i$ and a bit position $j$, and it holds one symbol of a fixed finite alphabet, written in the table in one-hot form.
The system $Q_n$ is a sum of penalties, one for each violation of a local rule on one cell or on two neighbouring cells.
We give the details, including the bit structure of the constraints, because the product form \eqref{eq:src:16.1} depends on it.

\smallskip
\noindent Step 1: the machine.
Replace $M$ by a machine that starts on blank tapes which are infinite in both directions.
The new machine has a loading phase in which it writes successive ones on the first tape, then a distinguished transition that ends the loading phase, and after that it rewinds to the initial position and runs $M$.
Its accepting state has an idle transition that preserves the tape symbols.
In the witness we shall require that the first $n$ transitions are loading transitions and that the next one is the transition which ends the loading phase.
The new machine then runs $M$ on the input $1^n$.
The overhead of loading and rewinding is $O(n)$.

\smallskip
\noindent Step 2: parameters and records.
Put $\nu=\nu(n)$ and choose
\[
a=\nu-2\ceil{\log_2\nu}-c_M,\qquad T_0=2^a,
\]
where the constant $c_M$ depends only on the machine; it is fixed in Step~3 and accounts for the local alphabet and for padding.
Since $2^{2\ceil{\log_2\nu}}\le 4\nu^2$, we have $T_0\ge 2^{\nu}/(2^{c_M+2}\nu^2)$.
For large $n$ this exceeds the time bound of the machine, the loading phase included, by a factor polynomial in $\nu$.
An accepting computation, padded by idle transitions, therefore has $T_0$ transitions, which we number by the times $i\in[0,T_0-1]$.

Tape positions are integers of $a+1$ bits, and every head starts at the position $2^a$.
A head moves by at most one position per transition, so at every time $i\le T_0-1$ its position lies between $1$ and $2^{a+1}-1$: up to the last recorded transition there is no wraparound.
For each tape and each time $i$ we define a record.
It consists of a key $(p(i),i)$, where $p(i)$ is the position of the head at time $i$, and a payload that contains the symbol read and the symbol written by transition $i$.
The key has $2a+1$ bits.
The keys of one tape are distinct because their time coordinates are distinct.

\smallskip
\noindent Step 3: cells, the alphabet and the witness index.
We use layers $\ell=0,\dots,2a-1$, each consisting of $T_0$ wires.
Layer zero represents the order of time.
Every subsequent layer is obtained from the previous one by one layer of switches of the network of \cref{src:16.3}, which has $2a-1$ layers of switches.
The final layer must be sorted by key.
Each wire is divided into the cells $(\ell,i,j)$ with $j=0,\dots,2a$, and a cell stores one bit of the key: first the position bits, from the most significant to the least significant, and then the time bits in the same order.

The alphabet of a cell is a fixed finite set that depends only on the machine.
A symbol holds, for each tape, the following data:
\begin{enumerate}[label=(\roman*)]
\item the key bit of the cell and the payload of its wire, the corresponding data of the current switch partner of the wire, and one bit that selects whether the two partners exchange their records;
\item a carry or borrow bit, used on layer zero for the update of the head position from one time to the next;
\item the key bit and the read symbol of the next wire, used on the final layer, and two Boolean flags, one for equality of the key prefixes of the two wires and one for their lexicographic order.
\end{enumerate}
A symbol also holds a transition from the finite transition set of the machine, used on layer zero, and flags which say whether the layer, the wire and the bit position of the cell are first, last or interior; the division of the bit positions into position bits and time bits is marked as well.
These flags let a single finite list of local constraints handle the boundaries.
All of this forms a fixed finite alphabet, independent of $\nu$ and $n$.
We encode its symbols in $\kappa$ bits.

An entry of the witness table is indexed by a cell together with a symbol code.
The layer index and the bit index each need at most $1+\ceil{\log_2\nu}$ bits, since $2a+1<2\nu$, and the wire index needs $a$ bits.
With the $\kappa$ symbol bits this makes
\[
a+2\bigl(1+\ceil{\log_2\nu}\bigr)+\kappa=\nu-c_M+\kappa+2
\]
bits.
Taking $c_M\ge\kappa+4$, we concatenate the four fields and fill the remaining bits with zeros, and obtain a witness index of $\nu$ bits.
We call a cell valid if its layer index and its bit index lie in the ranges above.
An index of the table is invalid if its cell is not valid or its padding is not zero.
Every other index is a pair $(c,\sigma)$ of a valid cell $c$ and a string $\sigma$ of $\kappa$ bits, and $w(c,\sigma)$ denotes the corresponding entry of the table $w$.

\smallskip
\noindent Step 4: the local constraints.
A constraint is either unary, that is, a condition on the symbol of one cell, or it belongs to an edge between two cells and specifies a finite relation of allowed pairs of symbols at the two endpoints.
The edges join cells at adjacent bit positions of one wire, cells of adjacent wires, cells of consecutive layers, and cells of switch partners.
Describing the constraints explicitly is necessary.
A global condition, for example that two lists are permutations of one another, would not have the product form that we need.

The constraints on layer zero say that it is a computation.
Along a wire, the cells at adjacent key bit positions must carry equal payloads and equal transitions.
The transition must be a legal transition of the machine for the payloads on all tapes.
On the first wire we require the initial state and the bits of the initial position, and on the last wire an accepting state.
On every wire the time bits of the key are constrained to be the bits of the wire index.
The transitions on the wires in the interval $0\le i<n$ are constrained to be loading transitions, and the transition on the wire $i=n$ to be the distinguished one.

Along the direction of time, adjacent wires must have consistent transition states.
For each tape and each cell of a position bit we enforce the binary update of the head position under the transition of the wire.
The least significant position bit has carry one.
For a move to the right, the carry into a higher bit is the carry at the next lower bit times the indicator that the current lower bit is one.
For a move to the left, the borrow is defined in the same way with the indicator that the lower bit is zero.
The new bit, which is the corresponding bit on the next wire, is the old bit XOR the carry or borrow, except that a transition without a move leaves all bits unchanged.
These are relations on adjacent bit cells of one wire and on corresponding bit cells of two consecutive wires, and they encode the indicated head movement.
The read and write payloads are constrained to agree with the transition on their wire.
Whether a read returns the symbol that is on the tape is not checked on layer zero.
That is checked on the sorted records.

The constraints on the intermediate layers say that every record is preserved.
Let $\pi(\ell)$ be the pairing bit, in the order of \cref{src:16.3}, of the layer of switches that leads from layer $\ell$ to the next layer.
The designated partner of wire $i$ on layer $\ell$ is the wire $i\oplus 2^{\pi(\ell)}$.
Along a wire, the switch bit and the payloads must be constant in the bit position.
Across the edge to its partner, the fields of a cell that copy the partner must be equal to the partner's own fields, and both wires must choose the same switch bit.
Along each edge to the next layer, the key bit and the payload on the next layer must either stay or be the copied data of the partner, according to the switch bit.
Thus every step is a simultaneous collection of disjoint exchanges, and no record is repeated or dropped.

The constraints on the final layer verify that the memory is consistent.
For consecutive wires $i$ and $i+1$ of the final layer, the key bit and the read symbol of wire $i+1$ are copied into the corresponding comparison fields of wire $i$, and the field for the next read is required to be constant along a wire.
The comparison of the two keys starts at the most significant key bit, with a flag $e$ for equality so far and a flag $l$ for strictly less so far.
From one bit position to the next, the flag $e$ is ANDed with the equality of the two new bits, and the flag $l$ is ORed with the condition that the keys were equal before and the new bit of wire $i$ is smaller than the new bit of wire $i+1$.
At the least significant bit we require $l$ to hold on every wire except the last, so that the key of each wire is strictly less than the key of the next.
At the last position bit, the flag $e$ records whether the two wires represent the same tape location.
The first read of the first wire must be blank.
On every consecutive pair we impose at that bit position: if the locations are equal, the read of wire $i+1$ is the write of wire $i$; if they differ, wire $i+1$ reads a blank.
The checks are carried out on every tape.

\smallskip
\noindent Step 5: correctness.
Suppose that all constraints hold.
The constraints on layer zero give a legal sequence of state transitions and head movements, with the prescribed times and positions.
The switches preserve the multiset of records of each tape.
The comparison on the final layer forces its list to be sorted strictly by position and then by time.
The final layer is therefore the sorted list of the records of layer zero, and the consecutive visits to one tape cell are the consecutive records for that location.
The conditions on reads and writes say that the first visit to a tape cell sees a blank and that every later visit sees the write that immediately precedes it.
By induction on time, all reads in the transition sequence of layer zero are correct.
The loading phase makes this a computation on $1^n$, and its last state is accepting.
Hence $1^n\in L$.

Conversely, let $1^n\in L$ with $n$ large.
An accepting computation, padded by idle transitions, provides the records of layer zero.
For each tape, route the permutation that sorts its records through the network, which is possible by \cref{src:16.3}; the tapes may choose their switches independently.
Fill the carry fields, the comparison fields and the fields that copy the partner according to these records.
Then all constraints hold.

\smallskip
\noindent Step 6: the constraints in product form.
A unary restriction may depend on the coordinates of its cell.
It then applies on a set of cells given by a selector, a vector of zeros and ones on the cell indices, and each selector that occurs is a short union of bit-product selectors.
The selectors fix fields and bits, test for a boundary, describe the prescribed loading interval, or select one time bit position together with a value of the matching bit of the wire number.
An interval of integers of $k$ bits is a union of $O(k)$ dyadic subcubes, as one sees by considering the first bit in which its endpoints differ.

The edges between adjacent cells are the identity on the fields that are not affected and the successor relation on one bit field.
The binary successor relation on a field of $k$ bits is a disjoint union of $k$ bit-product relations, determined by the position of the carry: the lower bits change from all one to all zero, the carry bit changes from zero to one, and the higher bits are equal.
These relations are truncated to the valid index intervals, or equivalently the selectors of valid cells are imposed on the relevant endpoints.
The partner edges at a fixed layer use one XOR mask and equality on the other fields.
There are $O(a)$ layers and $O(a)$ bit positions, and validity on layers and positions can even be enumerated explicitly.
Thus the families of edges and the selectors for forbidden symbols have a description of size $a^{O(1)}$.
We restrict all cell selectors to valid layers, wires and key bit positions and to the fixed padding.
Symbol codes that encode no symbol are forbidden.

\smallskip
\noindent Step 7: the system.
Put
\begin{align*}
Q_n(w)={}&\sum_{c\ \mathrm{valid}}\Bigl(\sum_{\sigma}w(c,\sigma)-1\Bigr)^{2}\\
&+\sum_{(c,c')\ \mathrm{edge}}\ \sum_{(\sigma,\sigma')\ \mathrm{forbidden}}w(c,\sigma)\,w(c',\sigma')\\
&+\sum_{c}\ \sum_{\sigma\ \mathrm{forbidden\ at}\ c}w(c,\sigma)+\sum_{u\ \mathrm{invalid}}w(u).
\end{align*}
Each summand is nonnegative on Boolean tables.
The sum is zero if and only if every valid cell has one symbol, this symbol is allowed, all edge constraints are obeyed, and the table vanishes at the invalid indices.
By Step~5 this proves \eqref{eq:src:16.2}, once we have checked that $Q_n$ is a quadratic product system.

Expanding the square gives
\[
\Bigl(\sum_{\sigma}w(c,\sigma)-1\Bigr)^{2}=\sum_{\sigma,\sigma'}w(c,\sigma)w(c,\sigma')-2\sum_{\sigma}w(c,\sigma)+1 .
\]
Summed over the valid cells, the quadratic part uses the all-ones matrix on the symbol bits together with the diagonal selectors of valid cells, the linear part has the coefficient $-2$, and the constant is the number of valid cells.
This number is $2a(2a+1)2^a$, which is less than $4\nu^2\cdot 2^{\nu}/(2^{c_M}\nu^2)\le N$.
An edge term is the bit-product relation on the cell fields tensored with the matrix of rank one, with entries zero and one, that selects the fixed pair of symbols.
The unary terms for invalid codes and for violations of the padding decompose into polynomially many bit-product selectors.
The number of possible pairs of symbols is a constant, and all integer coefficients can be kept at most two in absolute value by keeping repeated terms separate.
So $Q_n$ has the form \eqref{eq:src:16.1}, with $J=\nu^{O(1)}$ and $\abs{q_0}\le N$, and it is admissible.
All local terms involve at most a fixed number of witness entries.
The construction is uniform in the indices and requires only polynomial time in $n$.
\end{proof}

\begin{remark}\label{src:16.2:rem1}
The saving obtained in \cref{src:16.4} is significant.
The index space has size $2^{\nu}$, whereas the computation time that the hierarchy theorem protects is $2^{\nu}/\nu^5$.
Consequently a verifier that saves any fixed power of $N$ beats the hierarchy, even if its time is polynomial in the size of the proposed representation.
A tableau of quadratic size would not permit the modest saving developed next.
\end{remark}

\subsection{Verification of sums of balanced products}\label{sec:src:16.3}

We turn to the verifier.
It receives an integer table in a compressed algebraic form and has to decide whether the table is a Boolean zero of a quadratic product system, in time below the length of the table.
The quantities that it computes are pairings $\langle F,\rho F\rangle$ of the table with itself across a bit-product matrix $\rho$; for the identity matrix this is the moment of order two of \eqref{eq:src:5.8}.
We compute them here by an elementary contraction with an explicit exponent, and \cref{src:16.5:rem3} compares this choice with the contraction engines of \cref{sec:src:5}.
The difficulty is that our algebraic representation of a table need not use one fixed split of the coordinates.

The index set is now $[m]^d$, and the total space has $N=m^d$ coordinates.
As for the typed circuits of \cref{sec:src:5.1}, we call the $d$ coordinates of an index groups: the $k$th coordinate of $u\in[m]^d$ selects one of the $m$ variables of the $k$th group.
For a set $I\subseteq[d]$ of groups, $u_I$ denotes the restriction of $u$ to the groups in $I$, and $I^c$ is the complement of $I$.

\begin{definition}\label{src:16.3:def1}
A split of $[d]$ is a set $I$ of groups together with its complement $I^c$.
It is balanced if both $I$ and $I^c$ have between $d/3$ and $2d/3$ groups.
A balanced product is a table on $[m]^d$ of the form $u\mapsto g(u_I)h(u_{I^c})$ for a balanced split, where $g$ is a table that depends on the groups in $I$ and $h$ a table that depends on the groups in $I^c$.
\end{definition}

The representations that we verify are sums $F=\sum_{i\le s}g_ih_i$ of balanced products on $[m]^d$, where $g_i$ depends on a subset $I_i$ of the groups and $h_i$ on its complement.
We think of each factor as one table, of at most $m^{\lfloor 2d/3\rfloor}$ entries.
The splits of different summands may differ, and arbitrary signs and cancellation among the summands are allowed.
Balance enters twice below: every typed circuit can be cut into balanced products, by \cref{src:16.6}, and the contraction of \cref{src:16.5} uses that every side of a split has at least $d/3$ groups.

The basic step of the verifier is the pairing of two balanced products whose splits are unrelated.
The next lemma computes it with $N^{5/6}$ operations by elementary means, and with fewer when fast matrix multiplication is available.
We say that a commutative ring admits matrix multiplication of fixed size with square exponent $\omega'$ if two $n\times n$ matrices over the ring can be multiplied with $O(n^{\omega'})$ ring operations by an algorithm that is built recursively from a bilinear algorithm for matrices of one fixed size.

\begin{lemma}\label{src:16.5}
Let $g,h$ and $g',h'$ be products across two balanced splits $I$ and $J$ of $[d]$.
Over the integers or any commutative ring admitting matrix multiplication of fixed size with square exponent $\omega'\in[2,3]$, their pairing
\[
\langle gh,g'h'\rangle=\sum_{u\in[m]^d}g(u_I)\,h(u_{I^c})\,g'(u_J)\,h'(u_{J^c})
\]
uses $O(N^{(2+\omega')/6})$ ring operations.
If the two splits have exactly $d/2$ groups on each side, the bound becomes $O(N^{\omega'/4})$.
With the elementary matrix product by three nested loops, for which $\omega'=3$, this gives $O(N^{5/6})$ in general.
\end{lemma}

The reason for this saving is simple.
Superimpose the two splits.
There are only four intersection cells, regardless of the number of variables.
Each factor depends on two of the cells, so it is a matrix indexed by the two cells it touches, and the four factors form a cycle in those cells:
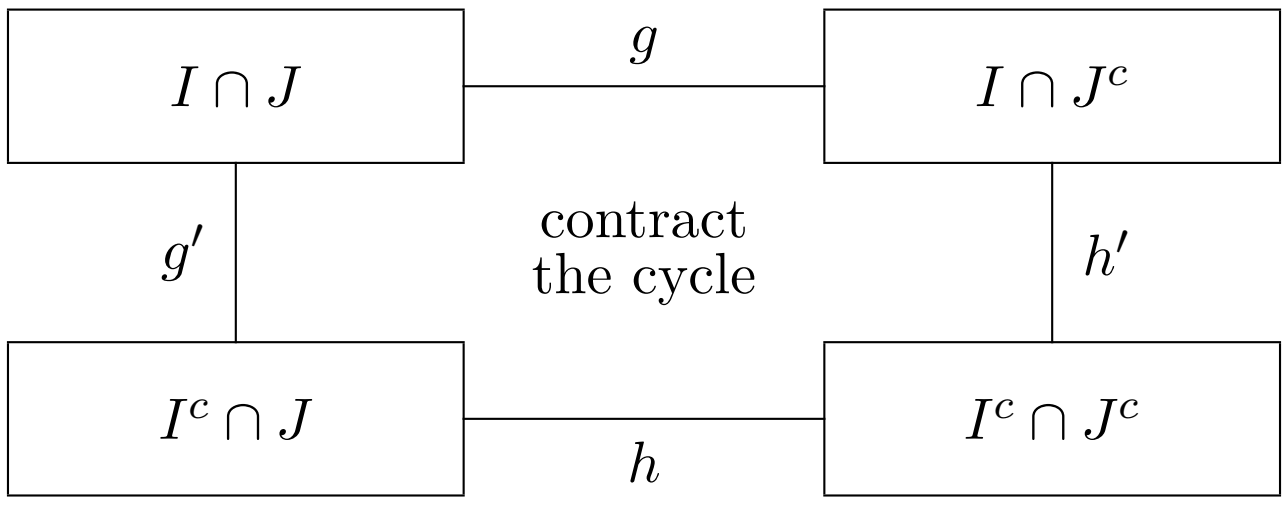
\begin{center}
\setlength{\unitlength}{1mm}
\begin{picture}(84,36)
\put(0,24){\framebox(30,10){$I\cap J$}}
\put(54,24){\framebox(30,10){$I\cap J^{c}$}}
\put(0,2){\framebox(30,10){$I^{c}\cap J$}}
\put(54,2){\framebox(30,10){$I^{c}\cap J^{c}$}}
\put(30,29){\line(1,0){24}}
\put(30,7){\line(1,0){24}}
\put(15,12){\line(0,1){12}}
\put(69,12){\line(0,1){12}}
\put(42,30.5){\makebox(0,0)[b]{$g$}}
\put(42,5.5){\makebox(0,0)[t]{$h$}}
\put(13,18){\makebox(0,0)[r]{$g'$}}
\put(71,18){\makebox(0,0)[l]{$h'$}}
\put(42,18){\makebox(0,0){\shortstack{contract\\the cycle}}}
\end{picture}
\end{center}
The pairing is the trace of the product of the four matrices.
One may begin by multiplying two disjoint pairs of adjacent matrices, and there are two ways to choose the pairs.
The balance of the splits guarantees that at least one of the two ways is inexpensive.
The verifier applies this observation to every pair of terms of a sum, and this is how it accommodates arbitrary cancellation among the terms.

\begin{proof}
Write the intersection cells in the cyclic order $I\cap J$, $I\cap J^c$, $I^c\cap J^c$, $I^c\cap J$, number them $1,2,3,4$, and put $e_i$ for their sizes divided by $d$; the indices of the cells are read modulo four.
Then $\sum_ie_i=1$.
Two neighbouring cells together form one side of one of the two splits, so all neighbouring sums $e_i+e_{i+1}$ are at least $1/3$.
Write an index as $u=(u_1,u_2,u_3,u_4)$ according to the four cells.
Then $g$ is a matrix in $(u_1,u_2)$, $h'$ a matrix in $(u_2,u_3)$, $h$ a matrix in $(u_3,u_4)$ and $g'$ a matrix in $(u_4,u_1)$, and
\[
\langle gh,g'h'\rangle=\sum_{u_1,u_2,u_3,u_4}g(u_1,u_2)\,h'(u_2,u_3)\,h(u_3,u_4)\,g'(u_4,u_1)
\]
is the trace of the product of the four reshaped matrices.
The side of these matrices that belongs to cell $i$ has length $N^{e_i}$.

Rectangular products are multiplied by blocking.
Put $\gamma'=3-\omega'\in[0,1]$.
For a product of a $p\times q$ matrix with a $q\times r$ matrix, blocking by the smallest of these dimensions gives the cost $O(pqr\min(p,q,r)^{-\gamma'})$: divide each dimension into blocks of that side length, pad the remainders, and apply the square bound to each of the $O(pqr/\min(p,q,r)^3)$ products of blocks.
The square bound is available in the following generality.
Let $\omega$ be the exponent of matrix multiplication over $\Q$.
For any fixed $\omega'>\omega$ the bound holds over all rings in which a fixed integer denominator $D_0$ is invertible: fix one bilinear algorithm over $\Q$ for matrices of a fixed size whose exponent approaches $\omega$, let $D_0$ be a common denominator of its coefficients, apply the algorithm recursively, and absorb the constant number of additions in the slack between its exponent and $\omega'$.
The base algorithm with seven products \cite{Str69} has integer coefficients and gives $\omega'=\log_27$ over every commutative ring without any denominator.

Define $c_i=e_i+\gamma'\min_{j\ne i}e_j$.
The product of the two matrices that share the cell opposite to cell $i$ sums over that cell and involves the three cells other than $i$.
Its three dimensions multiply to $N^{1-e_i}$ and the smallest of them is $N^{\min_{j\ne i}e_j}$, so it costs $O(N^{1-c_i})$.
In one way of pairing we form the two products that sum over the cells $1$ and $3$, and in the other the two products that sum over the cells $2$ and $4$.
The two ways of first multiplying disjoint adjacent pairs therefore have the respective costs
\[
O\bigl(N^{1-\min(c_1,c_3)}\bigr),\qquad O\bigl(N^{1-\min(c_2,c_4)}\bigr).
\]
The final trace has no larger exponent.
Indeed, after the products that sum over the cells $i$ and $i+2$ the trace runs over the other two cells and costs $N^{e_{i+1}+e_{i+3}}=N^{1-e_i-e_{i+2}}$, and $c_i\le e_i+e_{i+2}$ because $\gamma'\le 1$.

We claim that the larger of the two minima is at least $\tau=(1+\gamma')/6$.
This gives the first bound of the lemma, since $1-\tau=(5-\gamma')/6=(2+\omega')/6$.
Suppose the claim fails.
Then $c_i<\tau$ for some odd $i$ and $c_j<\tau$ for some even $j$, and the cells $i$ and $j$ are adjacent.
Let $x$ and $y$ be the sizes $e_i$ and $e_j$ of these two cells, and write the other two sizes as $p$ and $q$, in the cyclic order $x,y,p,q$.
Then $y+p$, $x+q$ and $x+y$ are at least $1/3$.
Let $z=\min(p,q)$.
The two quantities that are assumed to be below $\tau$ are $x+\gamma'\min(y,z)$ and $y+\gamma'\min(x,z)$.

If $z\ge\min(x,y)$, suppose $x\ge y$.
Then $\min(y,z)=y$, and the first of the two quantities is
\[
x+\gamma'y\ \ge\ (1+\gamma')(x+y)/2\ \ge\ \tau ,
\]
where the first inequality uses $x\ge y$ and $\gamma'\le 1$.
The other order is symmetric.
If $z=p<\min(x,y)$, the second quantity is $y+\gamma'p$, and
\[
y+\gamma'p\ \ge\ 1/3-(1-\gamma')p\ \ge\ \tau\qquad\text{when } p\le 1/6 ;
\]
otherwise $x>p>1/6$, and the first quantity is $x+\gamma'p>\tau$.
The case $z=q$ is symmetric.
In every case one of the two quantities is at least $\tau$, a contradiction.
This proves the claimed saving.

In exact balance we have $e_1+e_2=e_2+e_3=e_3+e_4=1/2$, so the cell sizes are $(x,1/2-x,x,1/2-x)$ for some $x$.
Then $c_1=c_3$ and $c_2=c_4$, and the larger of these two numbers is
\[
\max(x,1/2-x)+\gamma'\min(x,1/2-x)=(1-\gamma')\max(x,1/2-x)+\gamma'/2\ \ge\ (1+\gamma')/4 .
\]
So the best minimum is at least $(1+\gamma')/4$, and the cost is $O(N^{1-(1+\gamma')/4})=O(N^{\omega'/4})$.
This gives the bound for exact balance.

The exponents $\tau$ and $(1+\gamma')/4$ are the worst cases of this particular cost calculation with two bracketings.
They are attained at the cell sizes $(1/6,1/6,1/3,1/3)$ and $(1/4,1/4,1/4,1/4)$ respectively, up to the rounding of group sizes to integers.
They are not lower bounds against all contraction algorithms.
\end{proof}

A circuit does not come as a sum of balanced products, but a typed circuit can be cut into one.
By a typed circuit we mean a syntactically set-multilinear circuit as in \cref{sec:src:5.1}: every gate has a type, which is a set of groups, linear gates combine equal types, and product gates join disjoint types.
The circuit has full type if its output has type $[d]$.
Its output is then a polynomial $\sum_{u}F[u]\prod_{k}x_{k,u_k}$, and we identify the circuit with its coefficient table $F$ on $[m]^d$.
The entry $F[u]$ is the value of the circuit at the one-hot input for $u$, which sets the variable $x_{k,u_k}$ of each group to one and all other variables to zero; the same holds for a gate of type $I$ and the indices $u_I$.

\begin{lemma}\label{src:16.6}
A syntactically set-multilinear circuit of $S$ nodes and full type $[d]$, $d\ge 2$, expresses its output as a sum of at most $S$ balanced products as above.
Each factor table can be evaluated at a one-hot input in $O(S)$ ring operations, without expanding the original output table.
\end{lemma}

\begin{proof}
This is the heavy frontier argument of \cref{src:5.5} in its typed form.
A gate is heavy when its type has more than $2d/3$ groups.
The output is heavy, and no leaf is heavy, because a leaf has at most one group in its type and $d\ge 2$.
A heavy sum has heavy children, since linear gates combine equal types.
A heavy product has at most one heavy child, since the types of its children are disjoint and two heavy types together would have more than $d$ groups.
Call a heavy product gate a frontier gate if both of its children are nonheavy, and replace every frontier gate $\beta$ by an independent symbol $Y_\beta$.
Each remaining heavy gate is linear in these symbols: heavy sums have heavy children, and the other heavy products have just one heavy child, which they multiply by a nonheavy one.
So the output is $\sum_\beta Y_\beta H_\beta$, where $H_\beta$ is the cofactor of the symbol $Y_\beta$.

The cofactor of a frontier symbol is computed by one pass through the heavy gates: take the coefficient one at the chosen frontier gate and zero at the others, add and subtract at sums, and multiply by the light child at products.
Here the light child is the nonheavy one, with the value it has in the original circuit.
The cofactor has the type complementary to that of its frontier gate.

At a chosen frontier gate the two children have disjoint types with more than $2d/3$ groups in total, and neither child has more than $2d/3$.
So one of the two children, the larger one, has a type with between $d/3$ and $2d/3$ groups.
Select it as $g_i$ and multiply its sibling into the cofactor to obtain $h_i$.
The factor $h_i$ has the type complementary to that of $g_i$, so the split is balanced.
Each of the two factors thus has a circuit of size $O(S)$ for evaluation at the one-hot inputs; the pass for the cofactor uses the values of the light gates of the original circuit at that input.
Summing over the at most $S$ frontier gates gives the decomposition.
\end{proof}

The second ingredient of the verifier is a test that a described integer table is Boolean.

\begin{definition}\label{src:16.3:def2}
For an integer table $F$, the elementary quadratic Booleanity functional is
\[
\operatorname{Bool}(F)=\sum_{u}F[u]\,(F[u]-1).
\]
\end{definition}

Every integer $k$ satisfies $k(k-1)\ge 0$, with equality only at zero and one.
An integer table $F$ is therefore Boolean if and only if $\operatorname{Bool}(F)=0$.
Thus the paired tests $\operatorname{Bool}(F)=Q_n(F)=0$ characterize the Boolean accepting witnesses of \cref{src:16.4} among all integer tables.
This elementary use of integrality is not valid over the rationals or over a finite field.

The next lemma is the verifier.
It decides the two tests for a table given by a typed integer circuit, or directly by a sum of balanced products, with about $N^{\alpha}$ operations for a constant $\alpha<1$, although the table has $N$ entries.
In its statement $\norm{F}_1=\sum_u\abs{F[u]}$ is the coefficient norm of \cref{sec:src:5.1}, and $L$ bounds its logarithm; in this role the letter $L$ does not denote a language.
The letter $b$ stands for the number of bits of one group index; from \cref{sec:src:16.4} on, $b$ will denote a scalar height instead.
The bit encoding of $[m]^d$ writes an index with $bd$ bits, $b$ for each group, so that $\nu=bd$ and $N=2^{bd}$ in the notation of \cref{src:16.2:def1}.

\begin{lemma}\label{src:16.7}
Let $F$ be a syntactically set-multilinear integer circuit of full type with $S$ nodes, on $d$ equal groups of size $m=2^b$, with $\norm{F}_1\le 2^L$, and let $Q$ be a quadratic product system of length $J$ on the bit encoding of $[m]^d$.
For fixed $\omega'$ as in \cref{src:16.5}, write $\alpha=(2+\omega')/6$.
One can decide $\operatorname{Bool}(F)=Q(F)=0$ in
\[
O\bigl((J+1)S^2(N^{\alpha}+m^{\lfloor 2d/3\rfloor}\log(2N))\bigr)
\]
ring operations at precision $O(L+\log(2JN))$ bits, using an integer modulus coprime to the fixed denominators of the matrix multiplication.
If a sum of $s$ balanced pairs of integer tables with entry bit bound $\lambda$ is supplied instead, the analogous bit time is $s^2N^{\alpha}(\lambda+\log(2Ns))\log^{O(1)}(2Ns\lambda)$ times a polynomial in $J$.
\end{lemma}

The idea of the proof is that both tests are sums of pairings of balanced products.
Every matrix of the system acts on a balanced product one factor at a time, whatever the split, so each quadratic term of the system becomes a sum of at most $S^2$ pairings to which \cref{src:16.5} applies, and all computations can be carried out modulo an integer that is large enough to recognize zero.

\begin{proof}
Use \cref{src:16.6} to write $F=\sum_{i\le S}g_ih_i$ and to form the factor tables.
A factor table has at most $m^{\lfloor 2d/3\rfloor}$ entries, so at $O(S)$ ring operations per entry the total tabulation cost of the at most $2S$ tables is $O(S^2m^{\lfloor 2d/3\rfloor})$.

Let $\rho$ be a bit-product matrix on the $bd$ bits of the index.
The bits of one group lie on one side of any split, so for a product across a split $I$ we have $\rho(gh)=(\rho_Ig)(\rho_{I^c}h)$, where $\rho_I$ is the Kronecker product of the factors of $\rho$ at the bits of the groups in $I$.
The bit-product matrices thus act separately on the two factors of every term, even when the splits of the terms differ.
For each term of the system, the matrix can be applied to a factor table by visiting one bit axis at a time, which takes at most $O(\log N)$ passes through the table.
The pairings with bit-product vectors factor into two linear contractions, $\langle gh,\lambda\rangle=\langle g,\lambda_I\rangle\langle h,\lambda_{I^c}\rangle$.

Each quadratic pairing
\[
\langle F,\rho_jF\rangle=\sum_{i,i'\le S}\bigl\langle g_ih_i,\ \rho_j(g_{i'}h_{i'})\bigr\rangle
\]
expands into at most $S^2$ pairings of two balanced products, since each $\rho_j(g_{i'}h_{i'})$ is again a product across the split of $g_{i'}h_{i'}$.
These are at most $S^2$ contractions over four cells.
The Booleanity test $\operatorname{Bool}(F)=\langle F,F\rangle-\sum_uF[u]$ uses the identity matrix and the all-ones vector, which have bit-product form.
There are $J+1$ quadratic forms to evaluate.
By \cref{src:16.5} each contraction costs $O(N^{\alpha})$ ring operations, and the transformations of the factor tables and the linear terms cost $O((J+1)S\,m^{\lfloor 2d/3\rfloor}\log(2N))$.
Together with the tabulation this gives the asserted bound on the number of ring operations.

The coefficient norm bounds the magnitude of every integer that is finally tested.
Since $\rho_j$ has entries zero and one, $\abs{\langle F,\rho_jF\rangle}\le\norm{F}_1^2$, and likewise $\abs{\langle F,\lambda_j\rangle}\le\norm{F}_1$.
With $\abs{c_j},\abs{e_j}\le 2$ and $\abs{q_0}\le N$ it follows that $\abs{Q(F)}$ and $\abs{\operatorname{Bool}(F)}$ are at most $4(J+1)2^{2L}+N$.
Choose a power of a fixed prime not dividing $D_0$ which is strictly larger than twice this bound, where $D_0$ is the denominator from the proof of \cref{src:16.5}.
Its bit length is $O(L+\log(2JN))$.
All arithmetic can be carried out modulo this power, and a zero residue implies that the integer itself is zero.
The cofactors of \cref{src:16.6} need no height bound of their own, since they are only evaluated modulo a modulus whose precision is certified from the output.

For supplied tables the same calculation uses $s$ instead of $S$, and no tabulation is needed.
An entry of bit length at most $\lambda$ has absolute value below $2^{\lambda}$, so each product has norm at most $N2^{2\lambda}$ and $\norm{F}_1\le sN2^{2\lambda}$.
Hence $L=O(\lambda+\log(2Ns))$.
Standard bit arithmetic in nearly linear time, namely integer multiplication \cite{HvdH21} and its usual modular implementation, accounts for the precision factor, with an overhead for logarithmic addresses.
\end{proof}

\subsection{Scalar height}\label{sec:src:16.4}

The verifier of \cref{src:16.7} computes modulo an integer, and its cost grows with the bit length $L$ of the coefficient norm of the table that it tests.
For a circuit supplied by a guess, this bit length must be bounded by quantities that the lower bound charges.
The number of gates is not such a quantity.
If an unrestricted circuit builds large integer constants by repeated squaring, a small number of gates does not bound the lengths of the numbers in a modular verification argument.
The bound of \cref{src:5.1} is in terms of the complete formal degree, which can itself be exponential in the number of gates.
We can nevertheless charge something much smaller: the constant terms at the gates of the circuit, and nothing for the possibly huge formal degree of the intermediate polynomials.

In this section the size of a circuit is its number of nodes, which we also call gates.
For an integer circuit $C$ and a gate $v$ of $C$, let $f_v$ be the polynomial computed at $v$, so that $f_v(0)$ is its constant term.

\begin{definition}\label{src:16.4:def1}
For an integer circuit $C$ of size $s$, the scalar height and the charged size of $C$ are
\[
h(C)=\max_{v}\ceil{\log_2(\abs{f_v(0)}+1)},\qquad\kappa(C)=\max(s,h(C)),
\]
where the maximum is over all gates $v$ of $C$.
We write $\Delta$ for the depth of $C$ and $\delta(v)$ for the depth of a gate $v$, with leaves at depth zero.
\end{definition}

Leaf constants are included in this height measure, since a constant leaf is a gate whose polynomial is its constant.
The symbol $\kappa$ was used for a number of bits in the proof of \cref{src:16.4}; from here on it denotes the charged size.
A circuit of small scalar height can still contain huge intermediate polynomials of positive degree.
The following bound concerns their homogeneous parts of low degree, and the tables that we test are made of such parts.

\begin{lemma}\label{src:16.8}
If $h(C)\le b$, the homogeneous part of degree $j$ of the polynomial at a gate $v$ of depth $\delta(v)$ satisfies
\[
\norm{(f_v)_j}_1\le 2^{\,b+(b+1)\delta(v)j}\qquad(j\ge 0).
\]
\end{lemma}

\begin{proof}
For $j=0$ this is the height assumption: $\ceil{\log_2(\abs{f_v(0)}+1)}\le b$ gives $\abs{f_v(0)}<2^b$.
Put $R_v=2^{(b+1)\delta(v)}$, so that the claim reads $\norm{(f_v)_j}_1\le 2^bR_v^{\,j}$, and let $j\ge 1$.
We use induction on the depth.
The induction starts at variables and scalar leaves, where $R_v=1$: a variable has a part of degree one of norm $1\le 2^b$ and no parts of higher degree, and a scalar leaf has no parts of positive degree.

Let $v$ be a gate with two children, and let $R$ be the larger of the two values $R_w$ at the children $w$.
The children have depth at most $\delta(v)-1$, so $2^{b+1}R\le R_v$.
At a sum or difference the norm of $(f_v)_j$ is at most
\[
2\cdot 2^bR^j\le 2^b(2R)^j\le 2^bR_v^{\,j}.
\]
At a product, $(f_v)_j$ is the convolution of the homogeneous parts of the children, a sum of $j+1$ products of a part of degree $i$ and a part of degree $j-i$.
Its norm is at most
\[
(j+1)\,2^{2b}R^j\le 2^b(2^{b+1}R)^j\le 2^bR_v^{\,j},
\]
since $j+1\le 2^j$ and $b+j\le(b+1)j$.
\end{proof}

We use two ways to put a supplied circuit into the typed format that \cref{src:16.7} requires.
For an unrestricted circuit, the recurrence of \cref{src:5.13}, which keeps one component for every subset of the groups, produces all types on $d$ groups in $O(3^ds)$ nodes.
The output of full type is a part of the homogeneous component of degree $d$ of the original output, namely the sum of some of its monomials.
So its coefficient norm is bounded by \cref{src:16.8}, regardless of how big the other components are.
In the syntactically multilinear case one can do much better than this type extraction, whose cost is exponential in the number of groups.

Recall that a circuit in the variables $z_1,\dots,z_n$ is syntactically multilinear if the two children of every product gate have disjoint syntactic variable supports, where the syntactic variable support $A_v$ of a gate $v$ is the set of variables at the leaves below $v$.
For such a circuit every variable $z_i$ can be made into a group of two variables $\{y_i,x_i\}$, in which $x_i$ stands for the presence of $z_i$ in a monomial and $y_i$ for its absence.
The next lemma carries this out gate by gate, so that the sharing of the circuit is kept.
The same relabelling occurs in the proof of \cref{src:5.12}.

\begin{lemma}\label{src:16.9}
A syntactically multilinear circuit of $s$ nodes in variables $z_1,\dots,z_n$ can be converted in $O(ns)$ nodes into a syntactically set-multilinear circuit with groups $\{y_i,x_i\}$, whose typed output table either lists the coefficients of the multilinear polynomial or lists its Boolean evaluations.
The output norm in either version has logarithm $O(n+(b+1)(\Delta+1)n)$ if the original scalar height is at most $b$.
\end{lemma}

\begin{proof}
The polynomial $f_v$ at a gate $v$ is multilinear, and its monomials $z^T=\prod_{i\in T}z_i$ have $T\subseteq A_v$; write $f_v=\sum_{T\subseteq A_v}c_{v,T}z^T$.
For the coefficient version we replace the monomial form of $f_v$ by its representation of full type on the groups in $A_v$,
\[
F_v=\sum_{T\subseteq A_v}c_{v,T}\prod_{i\in T}x_i\prod_{i\in A_v\setminus T}y_i ,
\]
using $x_i$ for a variable that is present in a monomial and $y_i$ for one that is absent.
These polynomials are computed along the circuit.
A leaf $z_i$ becomes $x_i$, and a scalar leaf stays a scalar, of empty type.
At a sum or difference, the support $A_v$ is the union of the supports of the two children, and we pad the missing groups of either summand by their $y_i$, that is, we multiply the polynomial of a child $w$ by $\prod_{i\in A_v\setminus A_w}y_i$ before adding or subtracting.
At a product the supports are disjoint, and $F_v$ is the product of the polynomials of the children.
We pad the missing groups at the output as well, so that the output has full type $[n]$.
One stored circuit per original gate suffices, and each padding costs at most $O(n)$ nodes, which gives $O(ns)$ nodes.
The new circuit is syntactically set-multilinear, because its sums combine equal types and its products join disjoint types.
Its output table, indexed by $u\in\{0,1\}^n$ with $u_i=1$ for the choice of $x_i$ in group $i$, lists the coefficients of the multilinear polynomial $f$ at the output.

For evaluations, substitute each $z_i$ by $x_i$ as before, and use $x_i+y_i$ in place of $y_i$ for padding.
With $f=\sum_Tc_Tz^T$, the construction now yields the polynomial of full type
\[
\sum_{T}c_T\prod_{i\in T}x_i\prod_{i\notin T}(x_i+y_i)=\prod_i(x_i+y_i)\;f\Bigl(\frac{x_1}{x_1+y_1},\dots,\frac{x_n}{x_n+y_n}\Bigr).
\]
The right-hand side is a way to read the left-hand side; nothing is divided by $x_i+y_i$.
Expanding the products, the coefficient of $\prod_{i\in W}x_i\prod_{i\notin W}y_i$ is $\sum_{T\subseteq W}c_T$, which is the value of $f$ at the Boolean point with ones in the positions of $W$.
So the coefficient table of this polynomial evaluates $f$ on the Boolean cube.

For the norms, \cref{src:16.8} at the output gives $\norm{f_j}_1\le 2^{b+(b+1)\Delta j}$ for each degree $j$.
Summing through degree $n$, the coefficient table has norm $\norm{f}_1\le(n+1)2^{b+(b+1)\Delta n}$.
The table of evaluations consists of at most $2^n$ values, each of absolute value at most $\norm{f}_1$.
In both versions the logarithm of the norm is $O(n+(b+1)(\Delta+1)n)$.
\end{proof}

\subsection{The lower bounds}\label{sec:src:16.5}

We now combine the encoding of \cref{src:16.4}, the verifier of \cref{src:16.7} and the hierarchy theorem.
All proofs follow one pattern.
A nondeterministic machine guesses a description in the model under study, certifies its size and its height, converts it into a sum of balanced products, and runs the verifier.
If descriptions below a certain cost existed at all large lengths of the language, the machine would decide the language faster than the hierarchy theorem permits.

We fix the parameters.
Let $\omega$ be the exponent of matrix multiplication over $\Q$.
For a fixed $\omega'>\omega$, put $\sigma=(4-\omega')/6$, so that the exponent of \cref{src:16.7} is $\alpha=1-\sigma$.
Alternatively one may use any explicit multiplication exponent whose algorithm has integer coefficients, for example $\omega'=3$ or $\omega'=\log_27$, with the same definition of $\sigma$.
The elementary case $\omega'=3$ gives $\sigma=1/6$, and faster products increase it.
All constants in the polynomial overheads below may depend on the fixed degree or exponent parameters.
From here on the letter $\sigma$ denotes this exponent; it no longer denotes a symbol of the cell alphabet.

\begin{definition}\label{src:16.5:def1}
Let $\nu(n)=a_0n$ for a fixed positive integer $a_0$.
Using \cref{src:16.1}, choose a unary language
\[
L\in\NTIME(2^{\nu}/\nu^5)\setminus\NTIME(2^{\nu}/\nu^7),
\]
and let $Q_n$ be the quadratic product system that \cref{src:16.4} constructs for a machine deciding $L$ within the first time bound.
The witness table $D_n$ is the lexicographically first Boolean zero of $Q_n$ whenever one exists, and the zero table otherwise.
\end{definition}

The two time bounds are meant up to constant factors, and the hierarchy theorem applies to them.
The powers of two with the integer exponents $\nu-5\ceil{\log_2\nu}$ and $\nu-7\ceil{\log_2\nu}$ are time constructible.
They satisfy the gap condition of the theorem for adjacent lengths: the smaller bound at length $n+1$ divided by the larger bound at length $n$ is at most $2^{a_0+5}\nu(n)^5/\nu(n+1)^7$, which tends to zero.
By \eqref{eq:src:16.2}, for all sufficiently large $n$ the table $D_n$ is a Boolean zero of $Q_n$ if and only if $1^n\in L$.
We call $n$ a length in $L$ if $1^n\in L$.
The language $L$, the systems $Q_n$ and the tables $D_n$ depend on the choice of $a_0$: we take $a_0=1$ in \cref{src:16.10,src:16.11} and $a_0=d$ in \cref{src:16.12}.

\begin{remark}\label{src:16.5:rem1}
The coefficient function $(n,u)\mapsto D_n(u)$ is in $\mathsf{E}^{\NP}=\mathsf{TIME}(2^{O(\nu)})^{\NP}$.
To compute it, generate the polynomially described constraints explicitly, and find the lexicographically first of the witnesses of $N$ bits by querying an $\NP$ predicate on explicit witnesses, which asks whether a given prefix extends to a Boolean zero.
The total length of the queries and the number of queries are $2^{O(\nu)}$.
This explicitness is stronger than choosing a table by a counting diagonalization at the second level.
It does not put the coefficient function in the usual class $\VNP$.
\end{remark}

The first lower bound is against the objects that the verifier reads directly, namely sums of balanced products of integer tables.
No circuit is involved.
The cost of such a sum is measured by the number $s$ of products together with the bit length $\lambda$ of the entries of the tables.
The bound holds for every Boolean zero of $Q_n$ at the lengths in question, and the explicit table $D_n$ is one of them.
Here the index set is $\{0,1\}^n$, so there are $d=n$ groups of size $m=2$.
The theorem does not bound the number of products alone: sums whose tables have entries of more than $2^{(\sigma-\epsilon)n}$ bits are not excluded, and neither are products across splits that are not balanced.

\begin{theorem}\label{src:16.10}
Let $\nu=n$.
For every $\epsilon>0$, infinitely many lengths $n$ with $1^n\in L$ have the following property: no Boolean zero of $Q_n$ is a sum of $s$ balanced products of integer tables on $\{0,1\}^n$ of entry bit length at most $\lambda\ge 1$, if
\[
s^2\lambda\le 2^{(\sigma-\epsilon)n}.
\]
In particular the explicit table $D_n$ has this lower bound.
The conclusion holds with $\sigma=(4-\omega)/6$ by taking fixed exponents arbitrarily close to $\omega$ and decreasing the slack.
\end{theorem}

\begin{proof}
Suppose the statement fails for some $\epsilon>0$.
Then at every sufficiently large length $n$ with $1^n\in L$ some Boolean zero of $Q_n$ admits a description as in the theorem, with parameters $s$ and $\lambda$ satisfying $s^2\lambda\le 2^{(\sigma-\epsilon)n}$.
We decide $L$ on a nondeterministic random-access machine as follows.
On the input $1^n$ the machine constructs $Q_n$, which takes time polynomial in $n$ by \cref{src:16.4}.
It guesses $s$ and $\lambda$ within the stated budget, and it guesses the description, that is, $s$ balanced splits and the factor tables.
Guessing the splits and the factor tables costs at most $n^{O(1)}s\lambda 2^{2n/3}$ bits, since a factor table has at most $2^{2n/3}$ entries.
The machine checks that the guessed object has the size and the bit bounds it claims.
By \cref{src:16.7}, in its version for supplied tables and with $N=2^n$, $J=n^{O(1)}$ and $\alpha=1-\sigma$, it then checks the two integer zero tests $\operatorname{Bool}(F)=0$ and $Q_n(F)=0$ in bit time $n^{O(1)}s^2\lambda 2^{(1-\sigma)n}$.
Here we used that $\lambda\ge 1$ and that $s$ and $\lambda$ are at most $2^n$, so that $\lambda+\log(2Ns)=O(n\lambda)$ and the logarithmic factors are $n^{O(1)}$.
The machine accepts if both tests succeed.
The time to guess is within this bound, since $1-\sigma\ge 2/3$ and $s\ge 1$.
The total time is $n^{O(1)}2^{(1-\epsilon)n}$.

By integrality and \cref{src:16.4} the two tests succeed only on Boolean zeros of $Q_n$: an integer table with $\operatorname{Bool}(F)=0$ is Boolean, and a Boolean zero of $Q_n$ exists only if $1^n\in L$.
Thus the machine accepts no input outside $L$, and by assumption every large length in $L$ has some guess on which it accepts.
The finitely many small lengths are incorporated in the machine.
By the simulation of \cref{src:16.2}, a nondeterministic multitape machine decides $L$ in time $n^{O(1)}2^{(1-\epsilon)n}$, which is below $2^n/n^7$ for large $n$.
This contradicts the choice of $L$ by the hierarchy theorem.

The machine may guess all descriptions that fit within a capped time, and it verifies the size and the bit bounds of what it has guessed.
The argument requires no efficient procedure for finding a correct description.

For the last assertion, let $\epsilon>0$ and choose a fixed $\omega'>\omega$ with $(\omega'-\omega)/6<\epsilon/2$.
The statement for this $\omega'$ and the slack $\epsilon/2$ gives the statement for $\sigma=(4-\omega)/6$ and the slack $\epsilon$.
\end{proof}

The second lower bound is for syntactically multilinear integer circuits, and it is exponential in the number of variables.
We keep $\nu=n$.
The witness is the multilinear polynomial in $z_1,\dots,z_n$ whose coefficient table is $D_n$, where $z^u=\prod_{i:\,u_i=1}z_i$, or alternatively the multilinear polynomial whose table of values on the Boolean cube is $D_n$.
The resources are the size $s$, the scalar height $b$ and the depth $\Delta$ of the circuit.
The bound is not a bound on the size alone: a circuit whose scalar height is exponential in $n$ is not excluded by it.

\begin{headline}
\begin{theorem}\label{src:16.11}
For every $\epsilon>0$ and infinitely many $n$, every syntactically multilinear integer circuit of size $s$, scalar height $b$, and depth $\Delta$ computing $\sum_{u\in\{0,1\}^n}D_n(u)z^u$ or the multilinear polynomial whose Boolean values are $D_n$, satisfies
\begin{equation}\label{eq:src:16.3}
(b+1)(\Delta+1)s^2>2^{(\sigma-\epsilon)n}.
\end{equation}
Consequently $\kappa(C)>2^{(\sigma/4-\epsilon)n}$, and for $b=n^{O(1)}$ the size is $>2^{(\sigma/3-\epsilon)n}$ (after adjusting slack).
\end{theorem}
\end{headline}

\begin{proof}
Suppose that, for some $\epsilon>0$, circuits violating \eqref{eq:src:16.3} existed at all sufficiently large lengths $n$ with $1^n\in L$.
A nondeterministic verifier guesses numbers $s$, $b$, $\Delta$ within the budget $(b+1)(\Delta+1)s^2\le 2^{(\sigma-\epsilon)n}$ and a circuit with this budget, including its claimed height and depth bounds.
It checks the syntax of the circuit, which includes syntactic multilinearity and the depth.
It then evaluates every gate at the origin, in topological order, and aborts as soon as the bit bound $b$ on a constant term is exceeded.
A binary operation on two values within the bound has at most twice that bit length before the check, so this verification is finite and efficient.
The leaf constants in the encoding of the guessed circuit are charged by $b$ in the same way.

By \cref{src:16.9} the transformed typed circuit has $S=O(ns)$ nodes, on $n$ groups of size two, and an output coefficient norm of logarithm $O(n(b+1)(\Delta+1))$.
The coefficient version and the evaluation version of that lemma correspond to the two polynomials of the statement.
Apply \cref{src:16.7} to the typed circuit and $Q_n$.
With $N=2^n$ and $J=n^{O(1)}$, the number of ring operations is $n^{O(1)}s^22^{(1-\sigma)n}$ and the precision is $O(n(b+1)(\Delta+1))$ bits, so the bit time, including the guess, is at most
\[
n^{O(1)}(b+1)(\Delta+1)s^2\,2^{(1-\sigma)n}\le n^{O(1)}2^{(1-\epsilon)n}.
\]
This is strictly below the bound $2^n/n^7$ that the hierarchy forbids, at every large length in $L$.
The machine that guesses and checks in this way, with a cap on its time, has the same soundness as in the proof of \cref{src:16.10}: whenever it accepts, the typed output table is a Boolean zero of $Q_n$, even if the guessed circuit does not compute the chosen canonical witness $D_n$.
We get the same contradiction.
The argument shows in particular that there are infinitely many lengths in $L$ at which no witness at all has such a representation.

Finally, $\Delta+1\le s+1$ and $b\le\kappa(C)$, so the left side of \eqref{eq:src:16.3} is at most $(\kappa(C)+1)^2\kappa(C)^2\le 4\kappa(C)^4$.
This gives the bound on $\kappa(C)$ with a fourth root, after adjusting the slack.
If $b=n^{O(1)}$, the left side is at most $n^{O(1)}(s+1)s^2$, which gives the bound on the size with a third root, again with arbitrary slack.
\end{proof}

The third lower bound removes every restriction on the shape of the circuit.
In exchange the degree is fixed, and the bound is polynomial in the number of variables, with an exponent that grows linearly with the degree.
The witness is a set-multilinear polynomial of degree $d$ on $d$ groups of $m=2^n$ variables.
Its coefficient table is the witness table of \cref{src:16.5:def1} for $\nu=dn$, where an index of $dn$ bits is read as an element of $[m]^d$, with $n$ bits for each group.
We write $D^{(d)}_n$ for this table.
The resource is the size together with the scalar height.

\begin{headline}
\begin{theorem}\label{src:16.12}
Fix $d\ge 2$, put $m=2^n$, and construct the witness family using $\nu=dn$.
Define
\[
P_{d,n}=\sum_{u\in[m]^d}D^{(d)}_n(u)\prod_{k=1}^{d}x_{k,u_k},
\]
where the coefficient function refers to the witness at that index length.
For every $\epsilon>0$, infinitely often every integer circuit of size $s$ and scalar height $b$ for $P_{d,n}$ satisfies
\begin{equation}\label{eq:src:16.4}
9^d(b+1)s^3>m^{(\sigma-\epsilon)d}.
\end{equation}
In particular $\kappa(C)>m^{(\sigma/4-\epsilon)d}$.
For any prescribed constant $k$, choose a sufficiently large fixed $d$ to obtain $\kappa(C)>t^k$ for infinitely many $n$, where $t=dm$ is the number of variables.
With fixed alphabet $m=2^{b_0}$ and growing degree $d$ one instead obtains
\[
\kappa(C)>\bigl(2^{(\sigma/4-\epsilon)b_0}/\sqrt{3}\,\bigr)^{d}
\]
infinitely often, whenever the base is greater than one.
\end{theorem}
\end{headline}

The proof is that of \cref{src:16.11}, with the extraction of the component of full type from \cref{src:5.13} in place of \cref{src:16.9}.
The extraction costs a factor $3^d$ in the size, which enters the count of pairs of terms as $9^d$.

\begin{proof}
Guess an unrestricted circuit of size $s$ and certify its scalar height $b$ as before.
Use the recurrence of \cref{src:5.13} to extract the component of full type on the $d$ groups, as a syntactically set-multilinear circuit of at most $O(3^ds)$ nodes.
The component of full type consists of some of the monomials of the homogeneous part of degree $d$, so \cref{src:16.8}, together with $\Delta\le s$, bounds its norm by a logarithm $O((b+1)sd)$.
The guessed circuit need not otherwise be homogeneous or multilinear, and it need not have small formal degree.
\Cref{src:16.7}, with $S=O(3^ds)$, $N=m^d$ and a precision of $O((b+1)sd)$ bits, gives the verification bit time
\[
\poly(dn)\,9^d(b+1)s^3\,m^{(1-\sigma)d},
\]
which includes the polynomial cost of verifying the height and of extracting the typed circuit.
If \eqref{eq:src:16.4} failed at every large length in $L$, this time would be at most $\poly(dn)2^{(1-\epsilon)dn}$, which beats $2^{dn}/(dn)^7$ after the nondeterministic simulation of \cref{src:16.2}.
This yields the contradiction as in the proofs of \cref{src:16.10,src:16.11}.

For fixed $d$ the factor $9^d$ is a constant.
Since $(b+1)s^3\le 2\kappa(C)^4$, the inequality \eqref{eq:src:16.4} gives $\kappa(C)^4>m^{(\sigma-\epsilon)d}/(2\cdot 9^d)$, hence $\kappa(C)>m^{(\sigma/4-\epsilon)d}$ for large $n$.
The number of variables is $t=dm$, so for a prescribed $k$ any fixed $d$ with $(\sigma/4-\epsilon)d>k$ gives $\kappa(C)>t^k$ for infinitely many $n$.

For the variant with growing degree, fix the alphabet $m=2^{b_0}$ and use a tally input of length $d$ and $\nu=b_0d$, so that $d$ takes the role of the input length.
Keeping the factor $9^d$ in the bound, we get $\kappa(C)^4>2^{(\sigma-\epsilon)b_0d}/(2\cdot 9^d)$.
Since $9^{d/4}=\sqrt{3}^{\,d}$, this gives the displayed threshold on $\kappa(C)$, after adjusting the slack.
\end{proof}

\begin{remark}\label{src:16.5:rem2}
In the elementary case $\sigma=1/6$, the exponent on $\kappa$ in \cref{src:16.12} is $d/24$ up to arbitrarily small slack.
For example $d=73$ gives a bound in the number of variables that is better than cubic.
The particular number $73$ has no significance: the degree can be kept fixed while the prescribed polynomial exponent is made as large as desired.
The scope of the theorem is as follows.
It is a lower bound on the resource that combines size and scalar height, for a coefficient function in $\mathsf{E}^{\NP}$.
It is not a lower bound on size alone with arbitrary scalar constants that are not charged.
Nor is it a separation in which one fixed family in $\VNP$ is hard for every polynomial size exponent.
The topology of the supplied integer circuit, however, was left unrestricted.
\end{remark}

\begin{remark}\label{src:16.5:rem3}
The calculation above also explains how this method could improve.
Suppose that the index space has size $N=T^{r+o(1)}$ for the protected time $T$, and that the full verification, including guessing and bit costs, takes $S^cN^{\alpha+o(1)}$ for descriptions of charged size $S$.
Then the method excludes descriptions up to size $N^{(1/r-\alpha)/c-\epsilon}$, whenever $1/r>\alpha$.
This describes the guarantee that the method gives, and it implies no impossibility for other verifiers.
Here the routing construction of \cref{src:16.4} provides $r=1$.
The fourth power of the charged size enters because there are quadratically many pairs of terms and because the integer precision can itself be quadratic in the charged size.
Removing either cost would directly strengthen the lower bound.
The ordinary tableau of quadratic size, with $r\simeq 2$, would not suffice for the exponent of the contraction over four cells.
The stronger contraction engines of \cref{sec:src:5} offer an alternative with a different dependence on the size of the representation.
So an improvement of the exponent in the size of the coefficient space alone is not automatically an improvement of the lower bound.
\end{remark}

\subsection{Circuits without scalar leaves, branching programs and determinants}\label{sec:src:16.6}

The remaining lower bounds apply the same argument to more special models.
One useful special case avoids the question of scalar height altogether.
When the leaves of a circuit are all variables, the constant term of every gate is zero.
We call such a circuit scalar-free.
This is a restriction on the scalars only: the gates may be arranged in any way.
For scalar-free circuits the lower bounds of \cref{src:16.11,src:16.12} become bounds on the number of gates alone.

\begin{corollary}\label{src:16.13}
For every $\epsilon>0$ and infinitely many $n$, a scalar-free integer circuit of $s$ gates computing $P_{d,n}$ must satisfy $9^ds^3>m^{(\sigma-\epsilon)d}$.
A scalar-free syntactically multilinear circuit computing $\sum_{u\ne 0}D_n(u)z^u$ must satisfy $s^3>2^{(\sigma-\epsilon)n}$ infinitely often.
\end{corollary}

\begin{proof}
All scalar terms vanish, so the scalar height of a scalar-free circuit is zero.
For the first assertion take $b=0$ in the proof of \cref{src:16.12}; the inequality \eqref{eq:src:16.4} becomes $9^ds^3>m^{(\sigma-\epsilon)d}$.

In the multilinear case a scalar-free circuit cannot produce the constant coefficient $D_n(0)$, which is why the statement omits it.
The verifier guesses the omitted constant coefficient, which is zero or one, separately.
So we may use \cref{src:16.11} for the circuit with one additional constant leaf and one additional sum gate.
This circuit computes $\sum_uD_n(u)z^u$, its height is at most one, and its size is $s+2$.
Its depth is at most $s+1$, since the depth of the given circuit is at most $s$.
The inequality \eqref{eq:src:16.3} then gives $2(s+2)^3>2^{(\sigma-\epsilon)n}$, and the constant overhead is absorbed in the slack.
\end{proof}

\begin{remark}\label{src:16.6:rem1}
The conclusion of \cref{src:16.13} does not follow by the same argument if one allows the constants $-1,0,1$ at the leaves and leaves the formal degree unrestricted.
Repeated squaring of $1+1$ is the very example of a scalar of doubly exponential size.
For formulas, which are trees and have no shared gates, leaf constants of $b$ bits give scalar height $O((b+1)s)$, as one sees by bounding the products and sums at the origin along the tree.
The lower bounds therefore imply bounds on formula size, once the heights of the leaves are accounted for.
\end{remark}

Branching programs have an additional advantage for verification.
An integer algebraic branching program is a directed acyclic graph with a source and a sink, whose edges are labelled by affine forms with integer coefficients; it computes the sum, over all paths from the source to the sink, of the product of the labels along the path.
A path can be cut after half of its edges of positive degree.
This creates factors that are balanced with exactly $d/2$ groups on each side, where a circuit only gives sides between $d/3$ and $2d/3$, and the better exponent of \cref{src:16.5} for this case applies.
The resources in the next theorem are the number $v$ of vertices, the length $\ell$ of the longest path and the bit length $b$ of the coefficients of the labels.
As for circuits, the bit length is charged, and the theorem does not bound the number of vertices alone.

\begin{theorem}\label{src:16.14}
For $P_{d,n}$ of \cref{src:16.12}, $4\mid d$, let an integer algebraic branching program use $v$ vertices, longest path length $\ell$, and affine labels with coefficient bit length at most $b$.
Take a DAG with at most one labelled edge for each ordered vertex pair; parallel edges can be merged and their resulting height charged.
For every $\epsilon>0$ and infinitely many $n$,
\[
v^2\ell\,\bigl(b+1+\log_2(v(t+1))\bigr)\,4^d>m^{((4-\omega')/4-\epsilon)d},\qquad t=dm.
\]
In particular for $\ell\le v$ and $b\le m^{\epsilon d}$, the size exponent approaches $(4-\omega')d/12$.
The same bound applies to formulas, with the corresponding charge for the height of their labels, via their simulation by branching programs of linear size.
\end{theorem}

In a branching program every monomial of the output comes from a path, and a path can be cut at a vertex.
The proof cuts each path that contributes to degree $d$ right after the edge at which it reaches degree $d/2$.
The part of degree $d$ then becomes a sum, over the vertices and over the subsets of $d/2$ groups, of products of two factors, and the verifier is run on these products.

\begin{proof}
Separate every label into its constant part and its linear part.
Expanding the product of the labels along a path, we choose on every edge either the constant or the linear part, and we call the edge constant or linear accordingly; an extra degree counter on each path, running from zero to $d$, counts the linear edges.
The part of degree $d$ of the polynomial is the sum over the paths with exactly $d$ linear edges.
Cut each such path immediately after its $(d/2)$th linear edge.
This selects a unique cut vertex, even if constant edges follow it.
For a vertex $w$, let $a_w$ be the sum over the prefixes that end at $w$ with their $(d/2)$th linear edge, and let $b_w$ be the sum over the suffixes from $w$ of degree $d/2$.
Then the desired part of degree $d$ is $\sum_wa_wb_w$.
Its part of full type is the sum, over $w$ and over the subsets $I\subseteq[d]$ of size $d/2$, of the products $(a_w)_I(b_w)_{I^c}$, where the subscript denotes the set-multilinear component of the given type.
These are at most $v2^d$ terms, and their splits are balanced with exactly $d/2$ groups on each side.

All factor values at one-hot assignments can be found for all vertices simultaneously by a dynamic program along the paths, forward for the prefixes and backward for the suffixes, whose states record the subset of groups used so far; for the prefixes the states also retain the condition that the last edge is linear.
For a given split into halves there are $m^{d/2}$ assignments and at most $2^{d/2}$ component subsets, and the number of edges of the DAG is at most $v^2$.
Over all splits into halves this costs at most $v^24^d\poly(d)\,m^{d/2}$ ring operations, since at a one-hot assignment one needs from each label only its constant and the coefficients of the chosen variables.

Guessing and reading the affine labels costs at most $O(v^2t(b+1))$ bits.
The output norm has logarithm at most $O(\ell(b+1+\log(v(t+1))))$: there are at most $(\ell+1)v^{\ell}$ paths, and each contributes a product of up to $\ell$ labels of norm at most $(t+1)2^b$.
Applying the verification of \cref{src:16.7} to the supplied terms, with the pairings for exact balance from \cref{src:16.5}, costs $v^24^dm^{\omega'd/4}$ ring operations, up to factors polynomial in the index length.
The tabulation and the guessing are absorbed in this, because $d\ge 4$ and $\omega'\ge 2$.
Accounting for the precision, the bit time is at most
\[
\poly(dn)\;v^2\ell\,\bigl(b+1+\log_2(v(t+1))\bigr)\,4^d\,m^{\omega'd/4}.
\]
If the inequality of the theorem failed at all large lengths in $L$, this would be at most $\poly(dn)\,m^{(1-\epsilon)d}$, and the hierarchy argument of \cref{src:16.10} applies.

For the consequence, let $\ell\le v$ and $b\le m^{\epsilon d}$.
Then the left side of the inequality is at most $v^3m^{\epsilon d}4^d$ up to a factor logarithmic in $v$ and $t$, so $v$ exceeds $m^{((4-\omega')/12-\epsilon')d}$ for an $\epsilon'$ that tends to zero with $\epsilon$.
For formulas, the bound is applied to the branching program of linear size that simulates the formula, with its labels charged by their height.
\end{proof}

The determinant has a small branching program which does not divide.
We import it in the following form.

\begin{theorem}[{\cite{MV97}}]\label{src:16.15}
The determinant of an $r\times r$ matrix over a commutative ring is computed by a branching program, as a signed sum over paths, with $O(r^3)$ vertices and $O(r)$ path length, with labels matrix entries or signed constants.
\end{theorem}

This is the clow sequence construction of Mahajan and Vinay, in which we combine the two terminal signs into one signed sink.
Together with \cref{src:16.14} it gives a lower bound for determinantal representations of $P_{d,n}$ by integer matrices, in terms of the size $r$ of the matrices and the bit height $b$ of their entries.

\begin{corollary}\label{src:16.16}
At the same hard lengths and $4\mid d$, if $P_{d,n}=\det\bigl(A_0+\sum x_{k,j}A_{k,j}\bigr)$ with $r\times r$ integer coefficient matrices of bit height at most $b$, then
\[
r^7\bigl(b+1+\log_2(rt)\bigr)\,4^{d+O(1)}>m^{((4-\omega')/4-\epsilon)d}
\]
with suitable fixed constants and slack.
Thus for bounded or subexponential coefficient bit height in the stated range, the size exponent approaches $(4-\omega')d/28$.
\end{corollary}

\begin{proof}
Substitute each affine matrix entry of $A_0+\sum x_{k,j}A_{k,j}$ for the corresponding label in the determinant branching program of \cref{src:16.15}.
The result is an integer algebraic branching program for $P_{d,n}$ whose size is $O(r^3)$, whose path length is $O(r)$, and whose labels have coefficient bit length at most $b$.
So \cref{src:16.14} applies with $v^2\ell=O(r^7)$, which gives the seventh power; the constants are absorbed in the factor $4^{O(1)}$, and $\log_2(v(t+1))=O(\log_2(rt))$.
This is a lower bound on representations of the constructed hard polynomials.
No identification of these polynomials with the permanent is used.
\end{proof}

\subsection{Limits of the argument}\label{sec:src:16.7}

We close the section with what the proof leaves unanswered.
The argument relies on a particularly fortunate property of integer tables: one quadratic scalar certificate with nonnegative summands enforces Booleanity.
Over the rationals the same expression can vanish on tables that are not Boolean.
The time hierarchy also does not automatically protect a randomized verifier, nor a verifier for a fixed natural polynomial such as the permanent.
\Cref{sec:src:17} examines a different certificate for rational values, and the barrier to explicitness for lower bounds that are based on witnesses.
These questions are real mathematical obstructions.
The integer theorems of this section should not be mistaken for an unrestricted separation.

\section{Rational scalars and a quartic Booleanity certificate}\label{sec:src:17}

The lower bounds of \cref{sec:src:16} are for descriptions with integer entries, and integrality enters their proofs at one point.
The verifier there tests a supplied table $F$ with the quadratic sum
$\operatorname{Bool}(F)=\sum_u F[u](F[u]-1)$.
Every integer $k$ satisfies $k(k-1)\ge 0$, with equality only for $k=0$ and $k=1$, so an integer table on which this sum vanishes is Boolean.
The reasoning fails as soon as the entries of a supplied table may lie strictly between zero and one, where $k(k-1)$ is negative.
Choosing a larger modulus does not repair this, because the quadratic sum itself vanishes on rational tables that are not Boolean.

\begin{example}\label{src:17:ex1}
Take eight coordinates arranged as four cells with two possible symbols in each cell, and let
\[
F=(3/2,\,-1/2;\ 1/2,\,1/2;\ 1/2,\,1/2;\ 1/2,\,1/2),
\]
where the semicolons separate the cells.
Every cell sums to one.
The entries $3/2$ and $-1/2$ each contribute $3/4$ to the sum of $F[u](F[u]-1)$, and each of the six entries $1/2$ contributes $-1/4$, so the sum is $3/4+3/4-6/4=0$.
Yet none of the entries of $F$ is Boolean.
\end{example}

In geometric terms, the equation $\sum_u x_u(x_u-1)=0$ describes a sphere with centre $(1/2,\dots,1/2)$ that passes through all vertices of the cube, and such a quadratic sphere also contains many rational points that are not vertices.
To keep the verifier sound over the rationals we need a different certificate of Booleanity, and a different certificate means a different contraction problem.

The certificate we use is the sum $\sum_u(F[u]^2-F[u])^2$.
It is a sum of squares, so it vanishes only on Boolean tables, and \cref{src:17.1} shows that its degree, four, is the least possible for a certificate of this additive form.
The verifier must now compute a fourth moment of a table that is given as a sum of balanced products.
The second moment used in \cref{sec:src:16} led to contractions over two partitions of the coordinates.
The fourth moment leads to contractions over four unrelated partitions, and \cref{src:17.2} gives a saving for these.
With this saving the hierarchy argument of \cref{sec:src:16} applies to rational circuits.
The resulting lower bounds, in \cref{src:17.5}, are charged to the size of the circuit and to a height that measures the numerators and denominators of its scalar values.
The last two subsections say what the method does not give.
\Cref{sec:src:17.3} explains why the hard witness cannot be chosen with entries computable in polynomial time unless a further result in complexity theory is proved, and \cref{sec:src:17.4} separates this issue from that of the zero test.

\subsection{A certificate of degree four}\label{sec:src:17.1}

We look for a replacement of $\operatorname{Bool}$ of the same additive form: one polynomial $\phi$ is applied to every entry of the table and the values are added.
Such a sum is a combination of the power sums $\sum_u F[u]^j$, and these are the quantities that contraction algorithms can compute from a description of $F$ as a sum of products, without writing out the table.
We say that a polynomial $\phi$ with rational coefficients works as an additive certificate if, for rational tables $F$ of every finite length, the sum $\sum_u\phi(F[u])$ vanishes if and only if $F$ is Boolean.
The next lemma gives a certificate of degree four and shows that no smaller degree is possible.

\begin{lemma}\label{src:17.1}
For a rational table $F$ put $M_j(F)=\sum_u F[u]^j$.
Then
\[
B_4(F)=M_4(F)-2M_3(F)+M_2(F)=\sum_u\bigl(F[u]^2-F[u]\bigr)^2
\]
vanishes if and only if $F$ is Boolean.
Among additive certificates $\sum_u\phi(F[u])$ with a rational polynomial $\phi$, required to work for rational tables of all finite lengths, degree four is minimal.
\end{lemma}

\begin{proof}
Expanding the square gives $(F[u]^2-F[u])^2=F[u]^4-2F[u]^3+F[u]^2$, which shows that the two expressions for $B_4(F)$ agree.
The displayed sum consists of squares of rational numbers, and these are nonnegative.
So $B_4(F)=0$ holds if and only if $F[u]^2=F[u]$ for every $u$, that is, if and only if every entry is $0$ or $1$.

For minimality, let $\phi$ work as an additive certificate.
Applied to tables with one coordinate, the condition forces $\phi(0)=\phi(1)=0$ and shows that $\phi$ has no other rational zero.
Suppose that $\phi$ had opposite signs at two rational points $x$ and $y$ other than $0$ and $1$.
Write $\phi(x)=p/c$ and $\phi(y)=-q/c$ with positive integers $p$, $q$ and $c$.
The table with $q$ entries equal to $x$ and $p$ entries equal to $y$ is not Boolean, and its sum is
\[
q\cdot\frac{p}{c}-p\cdot\frac{q}{c}=0 .
\]
So positive integer multiplicities cancel the two rational weights, and the additive test vanishes on a rational table that is not Boolean, against the assumption on $\phi$.
Thus $\phi$ has one fixed sign at all rational points apart from its zeros $0$ and $1$.
The rationals are dense in the real line and $\phi$ is continuous, so $\phi$ takes no value of the opposite sign at any real point.
A polynomial changes sign at every real root of odd multiplicity.
Hence the roots of $\phi$ at zero and at one both have even multiplicity, and $x^2(x-1)^2$ divides $\phi(x)$.
The polynomial $\phi$ is not zero, since the zero polynomial vanishes on every table, and a nonzero polynomial divisible by $x^2(x-1)^2$ has degree at least four.
\end{proof}

To use $B_4$ we must compute the fourth moment of a table that is given only through a short description.
We recall the setting of \cref{sec:src:16.3}.
A table $F$ on $[m]^d$ is written as a sum $F=\sum_{i\le s}g_ih_i$ of balanced products.
The coordinates of $[m]^d$ form $d$ groups, the factor $g_i$ depends on a set $I_i$ of the groups, the factor $h_i$ depends on the complement $I_i^c$, and both sets have between $d/3$ and $2d/3$ groups.
We write $N=m^d$ for the number of entries of the table.
The second moment of $F$ expands into $s^2$ pairings of two products, and \cref{src:16.5} computes one pairing with fewer than $N$ operations.
Two splits cut the $d$ groups into four cells, every factor is a matrix indexed by two of the cells, and the four factors close up into a cycle whose trace is the pairing.

For a sum of balanced products, the fourth moment expands into quadruples of terms, and each quadruple contributes a sum of products of eight factors over all of $[m]^d$.
Four unrelated partitions can cut the groups into as many as sixteen cells, and the eight factors need not fit around a cycle as the factors of two partitions do.
The next lemma gives a direct saving for these quadruples.
Its proof consists of ring operations on the factor tables and never divides by the characteristic, so the saving holds in every ring that admits the matrix multiplication estimates of \cref{src:16.5}.
The constant $1/84$ in the exponent is what this elementary argument gives.
Sharper constants require a larger finite case analysis; see \cref{src:17.2:rem1}.

\begin{lemma}\label{src:17.2}
Let four products of pairs of tables on $[m]^d$ have all their splits balanced between $d/3$ and $2d/3$.
Their joint moment
\[
\sum_u\prod_{i=1}^4 g_i(u_{I_i})\,h_i(u_{I_i^c})
\]
can be computed, in a ring admitting the rectangular multiplication estimates of \cref{src:16.5}, in $O(N^{1-\gamma'/84})$ ring operations, where $N=m^d$ and $\gamma'=3-\omega'>0$.
\end{lemma}

The idea of the proof is to find three disjoint sets $A$, $B$, $C$ of coordinate groups, each with at least $d/84$ groups, such that every one of the eight factors is independent of the coordinates in at least one of the three sets.
Once the coordinates outside $A\cup B\cup C$ are fixed, the eight factors can be collected into three matrices, indexed by the pairs $(A,B)$, $(B,C)$ and $(C,A)$.
The sum over the remaining coordinates is the trace of the product of these matrices, and rectangular matrix multiplication computes it with a saving that grows with the smallest of the three sets.
The sets $A$ and $B$ are found by a counting argument on the at most sixteen cells of the four partitions.
One configuration admits no suitable set $C$, and there a simpler factorization gives an even larger saving.

\begin{proof}
Step 1: atoms and their masses.
Give every coordinate group $k$ a signature in $\{0,1\}^4$, whose $i$-th bit is $1$ if $k\in I_i$ and $0$ if $k\in I_i^c$.
The signature says which side of each of the four splits contains the group.
We group all coordinate groups of equal signature into atoms, and for a signature $a$ we write $\mu(a)$ for the size of its atom divided by $d$.
The sixteen masses $\mu(a)$ are nonnegative and sum to one.
For an index $i\in\{1,2,3,4\}$ and a bit value, the eight signatures whose $i$-th bit has that value form a half-cube of $\{0,1\}^4$.
The atoms of a half-cube make up one side of the $i$-th split, so by balance each of the eight half-cubes has total mass at least $1/3$.
We call an atom heavy if its mass is at least $1/84$, and we use the same word for its signature.

Step 2: there are two heavy atoms at Hamming distance at least three.
To see this, assume that the heavy signatures have pairwise distance at most two.
At least one atom is heavy, since otherwise the total mass is less than $16/84$.
Exchanging the two sides of a split flips one bit in every signature and changes neither the hypotheses nor the distances, so we may translate one heavy signature to zero.
Every heavy signature then has weight at most two.
We identify a signature with the set of indices at which its bit is one.
Two heavy signatures of weight two intersect, because two disjoint pairs are at distance four.
So the heavy signatures of weight two form a pairwise intersecting family of two-element subsets of $\{1,2,3,4\}$.
Such a family is either contained in a star, meaning that all its members have a common index, or it consists of the three pairs inside a set of three indices, which we call a triangle.
A heavy signature $\{l\}$ of weight one lies inside every heavy pair, because its distance to a pair that does not contain $l$ is three.
There are four cases.
\begin{enumerate}[label=(\alph*)]
\item No heavy signature has weight two.
Then all heavy signatures lie in the ball of radius one about zero.
\item Exactly one heavy signature $\{i,j\}$ has weight two.
Any heavy singleton lies in its support $\{i,j\}$, so all heavy signatures are zero at each of the two indices outside $\{i,j\}$.
\item At least two different heavy pairs occur and they form a star with common index $c$.
Every heavy singleton lies in all of them and so equals $\{c\}$.
The heavy signatures are zero, possibly $\{c\}$, and pairs containing $c$, so the family lies in the ball of radius one about $\{c\}$.
\item The heavy pairs form a triangle.
Every heavy singleton is supported on the same three indices, so all heavy signatures are zero at the fourth index.
\end{enumerate}
In cases (b) and (d) some coordinate of the signature is constant on the heavy signatures.
In cases (a) and (c) the heavy signatures lie in a ball of radius one about some signature $y$.

If a coordinate is constant on the heavy signatures, the opposite half-cube consists of eight atoms that are not heavy.
Its mass is then less than $8/84<1/3$, a contradiction with balance.
If the heavy signatures lie in a ball of radius one about $y$, consider for each index $i$ the half-cube of signatures that differ from $y$ in the $i$-th bit.
It contains only one possible heavy atom, namely $y\oplus e_i$, where $e_i$ is the $i$-th unit vector.
Its other seven atoms have total mass less than $7/84$, so the mass of $y\oplus e_i$ must exceed $1/3-7/84=1/4$.
The four atoms $y\oplus e_i$ are distinct, which gives total mass greater than one over the four indices.
This contradiction proves the claim.

Step 3: three blocks.
Fix heavy atoms $a$, $b$ of distance at least three, and use their sets of coordinate groups as two blocks $A$, $B$.
We choose a third block $C$, disjoint from $A$ and $B$, such that every factor table is independent of the coordinates in at least one of $A$, $B$, $C$.
We say that the factor misses that block.
The two factors $g_i$ and $h_i$ of the $i$-th product depend on the coordinates in the two half-cubes given by the $i$-th bit.

If the distance is three, the signatures $a$ and $b$ have a common bit in the one remaining index.
Let $C$ be the union of all atoms whose signature is opposite to this common bit at that index.
It is one side of a split, so its mass is at least $1/3$.
At an index where $a$ and $b$ differ, each of the two factors contains one of the two atoms in its half-cube and misses the other, so it misses $A$ or $B$.
At the index of the common bit, one factor depends on the half-cube that contains $a$ and $b$ and misses $C$, and the other depends on the opposite half-cube and misses both $A$ and $B$.

If the distance is four, let $C$ be the union of the remaining fourteen atoms.
At every index the atoms $a$ and $b$ lie in opposite half-cubes, so again each factor misses at least one block, namely $A$ or $B$.

Step 4: the trace of a product of three matrices.
Assign every factor to one block that it misses; a factor that misses more than one block can be assigned arbitrarily to one of them.
Fix values of the coordinates outside $A$, $B$, $C$.
Multiply the factors assigned to $C$ into a matrix $X$ whose rows are indexed by the values $u_A$ of the coordinates in $A$ and whose columns are indexed by $u_B$.
In the same way multiply those assigned to $A$ into a matrix $Y$ indexed by $(u_B,u_C)$, and the rest into a matrix $Z$ indexed by $(u_C,u_A)$.
The sum over the coordinates in $A$, $B$, $C$ of the product of the eight factors is
\[
\sum_{u_A,u_B,u_C}X[u_A,u_B]\,Y[u_B,u_C]\,Z[u_C,u_A]=\tr(XYZ).
\]
The dimensions of the three matrices are $p=m^{\abs{A}}$, $q=m^{\abs{B}}$ and $r=m^{\abs{C}}$.
Tabulating the matrices costs $O(pq+qr+rp)$ operations.
By the rectangular estimate in the proof of \cref{src:16.5}, the product $XY$ costs $O(pqr\min(p,q,r)^{-\gamma'})$ operations, and the trace of its product with $Z$ costs $O(pr)$ more.
Since $\gamma'\le 1$, all of these are $O(pqr\min(p,q,r)^{-\gamma'})$.
Repeating this for each of the $m^{d-\abs{A}-\abs{B}-\abs{C}}$ values of the outer coordinates gives a total of
\[
O\bigl(N\,m^{-\gamma' d\min(\mu(A),\mu(B),\mu(C))}\bigr)
\]
operations, where $\mu$ of a block denotes its number of groups divided by $d$.
So rectangular multiplication saves a factor $m^{\gamma' d\min(\mu(A),\mu(B),\mu(C))}$ over the trivial count $N$, and this includes the cost of tabulating the matrices.
The blocks $A$ and $B$ are heavy atoms.
If $C$ has mass at least $1/84$, the minimum is at least $1/84$ and the cost is $O(N^{1-\gamma'/84})$, the desired bound.
This settles distance three, where $\mu(C)\ge 1/3$, and distance four when $\mu(C)\ge 1/84$.

Step 5: the remaining case.
The only remaining case is distance four with $\mu(C)<1/84$.
A half-cube that contains $a$ but not $b$ consists of $a$ and seven atoms of $C$, so balance implies $\mu(a)>1/3-1/84>1/4$, and likewise $\mu(b)>1/4$.
By Step 3, each of the eight factors depends on at most one of $A$, $B$.
For each fixed value on $C$, the sum over the coordinates in $A$ and $B$ is therefore the product of two sums: the sum over $u_A$ of the product of the factors that depend on $A$, and the sum over $u_B$ of the product of the other factors.
We compute the two sums separately and multiply them.
This costs $O(m^{\abs{A}}+m^{\abs{B}})$ operations for each value on $C$, and hence
\[
O\bigl(N/m^{\min(\abs{A},\abs{B})}\bigr)
\]
in total, rather than $N$.
Since $\min(\abs{A},\abs{B})>d/4$, this is $O(N^{3/4})$, a stronger saving than the one claimed.

All steps add and multiply entries of the factor tables, and the matrix product is used under the stated hypothesis on the ring.
No step divides by the characteristic.
\end{proof}

The lemma also covers the lower moments.
A joint moment of three balanced products is a joint moment of four after we adjoin a fourth product of two tables with all entries equal to one, on any balanced split, so the same bound holds for the third moment.
The second moment already has the stronger bound $O(N^{(2+\omega')/6})$ of the contraction over four cells in \cref{src:16.5}.
An algorithm for a sum of $s$ balanced products can therefore check a certificate of the fourth order by at most $s^4$ such contractions for the fourth moment, and fewer for the lower ones.
There is no need to construct any of the entrywise products, such as the table with entries $F[u]^2$, as a circuit.

\subsection{Rational heights and exact verification}\label{sec:src:17.2}

A circuit with rational constants can hide long numbers in its numerators and also in its denominators.
For integer circuits, \cref{sec:src:16.4} charged only the constant terms $f_v(0)$ of the polynomials $f_v$ computed at the gates $v$, through the scalar height $h(C)=\max_v\ceil{\log_2(\abs{f_v(0)}+1)}$.
We keep this principle and charge the denominators of the constant terms as well.
The verifier needs two things from a guessed rational circuit: an integer multiple of its output table, and a bound on the size of that multiple.
\Cref{src:17.3} supplies both, and it clears denominators only in the homogeneous components of low degree, which are the ones the verifier uses.
The verifier is \cref{src:17.4}, and the lower bounds that follow from it are in \cref{src:17.5}.

\begin{definition}\label{src:17.2:def1}
Let $C$ be a rational circuit, that is, a circuit as in \cref{sec:src:16.4} whose scalar leaves are rational numbers, and let $f_v$ be the polynomial computed at gate $v$.
Let $\Lambda$ be the least common multiple of the reduced denominators of its scalar values $f_v(0)$ at all gates.
The rational scalar height of $C$ is
\[
h_{\Q}(C)=\Bigl\lceil\log_2\bigl(1+\max(\Lambda,\max_v\abs{\Lambda f_v(0)})\bigr)\Bigr\rceil .
\]
\end{definition}

So $h_{\Q}(C)\le b$ says that one positive integer $\Lambda<2^b$ clears the denominators of all scalar values, and that the integers $\Lambda f_v(0)$ are smaller than $2^b$ in absolute value.
Every scalar leaf is a gate, so this measure includes all rational scalar leaves.
It does not charge the coefficients of positive degree at intermediate gates, which may be arbitrary.
It is a natural rational counterpart of the integer scalar height $h(C)$.

The next lemma is the rational form of \cref{src:16.8}.
It bounds the homogeneous component of degree $j$ at a gate and gives a power of $\Lambda$ that makes this component integral.
The exponent of that power depends on the depth and on $j$ only, so components of other degrees, however large, play no role.
As in \cref{src:16.8}, $\delta(v)$ denotes the depth of the gate $v$; every child of $v$ has depth at most $\delta(v)-1$, and leaves have depth at least zero.

\begin{lemma}\label{src:17.3}
If $h_{\Q}(C)\le b$ and gate $v$ has depth $\delta(v)$, the homogeneous component of degree $j$ satisfies
\[
\Lambda^{\delta(v)j+1}(f_v)_j\in\Z[x],\qquad \norm{(f_v)_j}_1\le 2^{b+(b+1)\delta(v)j}.
\]
\end{lemma}

\begin{proof}
We use induction on the depth of the gate.

Degree zero.
The component $(f_v)_0$ is the scalar $f_v(0)$.
By the definition of $\Lambda$ the number $\Lambda f_v(0)$ is an integer, and the height bound gives $\abs{f_v(0)}\le\abs{\Lambda f_v(0)}<2^b$.
So for degree zero both claims hold at every gate, by the definition of $\Lambda$ and of the height.

Leaves.
A scalar leaf has no component of positive degree.
A variable leaf has the single component $(f_v)_1=x_i$, which has integer coefficients and norm one.
So the leaf cases are immediate.

Norms in positive degree.
The norm induction in \cref{src:16.8} applies to the absolute values of the rational coefficients; we repeat it.
Let $j\ge 1$ and put $R=2^{(b+1)(\delta(v)-1)}$, so that every child $c$ of $v$ satisfies $\norm{(f_c)_i}_1\le 2^bR^i$ for all $i\ge 0$.
At a sum or difference, the norm of $(f_v)_j$ is at most $2\cdot 2^bR^j\le 2^b(2R)^j$.
At a product, $(f_v)_j$ is the sum of the $j+1$ products of a component of degree $i$ of one child and a component of degree $j-i$ of the other.
Its norm is at most
\[
(j+1)\,2^{2b}R^j\le 2^b\,(2^{b+1}R)^j ,
\]
since $j+1\le 2^j$ and $2^b\le 2^{bj}$.
In both cases the bound is at most $2^b(2^{b+1}R)^j=2^{b+(b+1)\delta(v)j}$.

Denominators in positive degree.
Let $j\ge 1$.
By induction, for each child $c$ of $v$ and each $i\ge 0$ the power $\Lambda^{(\delta(v)-1)i+1}$ clears the denominators of $(f_c)_i$.
At a sum or difference, $(f_v)_j$ is the sum or difference of the components of degree $j$ of the two children.
Sums are cleared by the larger exponent of the two children, which is at most $(\delta(v)-1)j+1\le\delta(v)j+1$.
A contribution to a product in degree $j\ge 1$ from degrees $i$, $j-i$ requires denominator exponent at most
\[
(\delta(v)-1)i+1+(\delta(v)-1)(j-i)+1\le\delta(v)j+1 .
\]
The left side equals $(\delta(v)-1)j+2$, and the inequality holds because $j\ge 1$.
This completes the induction.
\end{proof}

We now describe the verifier.
Throughout, $Q$ is a quadratic product system of length $J$ in the sense of \eqref{eq:src:16.1}, on the bit encoding of $[m]^d$, and $N=m^d$.
As in \cref{src:16.7}, a typed circuit on $[m]^d$ is a syntactically set-multilinear circuit whose output has full type on $d$ groups of size $m$; we use the same letter $F$ for the circuit and for its output table on $[m]^d$.
The next lemma is the rational version of \cref{src:16.7}.
The verifier receives a typed rational circuit together with a power $D$ of the common denominator that makes the output table integral.
In place of the quadratic test $\operatorname{Bool}(F)=0$ it performs the quartic test $B_4(F)=0$.
The fourth moment costs $S^4$ contractions where the second cost $S^2$, and this is the origin of the term $S^4N^{1-\eta}$ in the bound.
All arithmetic is done modulo an integer in which the denominators are invertible.

\begin{lemma}\label{src:17.4}
Let $F$ be a typed rational circuit of size $S$ on $[m]^d$, $m$ a power of two, with all leaf denominators dividing a supplied $\Lambda$.
Suppose $D$ is a known power of $\Lambda$, $DF$ has integer coefficients, and both $D$ and $\norm{DF}_1$ are at most $2^L$.
With $\eta=\gamma'/84$ as in \cref{src:17.2}, one can decide whether $F$ is Boolean and $Q(F)=0$ by
\[
O\Bigl(S^4N^{1-\eta}+(J+1)S^2\bigl(N^{(2+\omega')/6}+m^{\floor{2d/3}}\log(2N)\bigr)\Bigr)
\]
ring operations at precision $O(L+\log(2JN)+\log(2\Lambda))$ bits, with polylogarithmic overhead for the bit arithmetic and the cost of checking the supplied bound on the denominator and the height where needed.
\end{lemma}

\begin{proof}
The number of operations.
We use the balanced split of \cref{src:16.6}: the output is a sum of at most $S$ balanced products, and each entry of a factor table is computed with $O(S)$ ring operations.
As in the proof of \cref{src:16.7}, tabulating all factor tables costs $O(S^2m^{\floor{2d/3}})$ operations.
The fourth moment $M_4(F)$ has at most $S^4$ terms, one for each quadruple of products, and each is handled by \cref{src:17.2} with $O(N^{1-\eta})$ operations.
The third and second moments are no more expensive, by the paragraph after the proof of \cref{src:17.2}.
The pairings $\langle F,\rho_jF\rangle$ and $\langle F,\lambda_j\rangle$ of the system $Q$ are handled as in \cref{src:16.7}.
The bit-product matrices $\rho_j$ are applied to the factor tables one bit axis at a time, in $O(\log N)$ passes through a factor table, and each quadratic pairing then expands into at most $S^2$ contractions of \cref{src:16.5}.
Adding these counts gives the stated number of ring operations.

The ring.
To compute in exact finite arithmetic, it suffices to choose an integer modulus coprime to $\Lambda$ and to the fixed denominator $D_0$ of the matrix multiplication algorithm in \cref{src:16.5}.
For instance, powers of $1+\Lambda D_0$ have this property and avoid any search for a prime.
We choose the least power of $1+\Lambda D_0$ that is larger than $2^{4L+4}+16(J+1)N$.
It exceeds this threshold by a factor of at most $1+\Lambda D_0$, so it has the bit length $O(L+\log(2JN)+\log(2\Lambda))$ stated in the lemma.
The leaf denominators divide $\Lambda$ and are therefore invertible in the ring of integers modulo this power, so the circuit $F$ can be evaluated there.
Inversion uses the extended Euclidean algorithm, with divide and conquer for large integers.
It has the standard near-linear cost in bit operations, as do the other operations on residues.

Booleanity.
Write $v=DF$ entrywise; this is a table of integers.
The numerator of $B_4(F)$ with denominator $D^4$ is the integer
\[
A=\sum_u\bigl(v[u]^2-Dv[u]\bigr)^2,\qquad 0\le A\le\bigl(\norm{v}_1^2+D\norm{v}_1\bigr)^2\le 2^{4L+2}.
\]
The verifier computes the residue of $B_4(F)=M_4(F)-2M_3(F)+M_2(F)$, which is the residue of $D^{-4}A$.
Since $D$ is invertible modulo the chosen modulus, this residue is zero if and only if $A$ is divisible by the modulus.
The modulus is larger than $A$, so the computed zero condition is the condition $A=0$, and $A=0$ means $B_4(F)=0$.
Hence the test passes if and only if $F$ is Boolean, by \cref{src:17.1}.

The system.
Suppose that $F$ has passed the Booleanity test.
Then $Q(F)$ is an integer.
The matrices $\rho_j$ and the vectors $\lambda_j$ have entries zero and one, the weights $c_j$, $e_j$ have absolute value at most two, and $\abs{q_0}\le N$.
So $\abs{Q(F)}\le 2JN^2+2JN+N$, which is of magnitude $O((J+1)N^2)$ and less than $4(J+1)N^2$.
Alternatively one can apply the norm bound from the proof of \cref{src:16.7} with $\norm{F}_1\le N$.
The modulus may additionally be chosen larger than $8(J+1)N^2$, and this does not change the order of the stated precision.
The modular zero test for $Q(F)$ is then exact as well.
This last step uses that $Q(F)$ is a small integer, which is known only after Booleanity has been verified.
\end{proof}

We can now repeat the hierarchy argument of \cref{sec:src:16.5} for rational descriptions.
We recall its setting.
For a linear function $\nu(n)$, the unary language $L$ lies in $\NTIME(2^\nu/\nu^5)$ and not in $\NTIME(2^\nu/\nu^7)$, and $Q_n$ is the admissible quadratic product system of \cref{src:16.4}, whose Boolean zeros are the accepting witnesses for the input $1^n$.
We call $n$ a yes length if $1^n\in L$.
At a yes length, $D_n$ is the lexicographically first Boolean zero of $Q_n$.
With $\nu=n$, the witness polynomial of \cref{src:16.11} is either $\sum_{u\in\{0,1\}^n}D_n(u)z^u$ or the multilinear polynomial whose Boolean values are $D_n$.
The polynomial $P_{d,n}$ of \cref{src:16.12} has fixed degree $d\ge 2$ and uses $\nu=dn$ and $m=2^n$.

The theorem below has the same three forms as the integer results \cref{src:16.10,src:16.11,src:16.12}.
The exponent $\sigma$ of those results is replaced by $\eta=\gamma'/84$, the size enters with higher powers because the fourth moment has $s^4$ terms where the second moment has $s^2$, and the height is the rational scalar height.
Every constant in it comes from the elementary argument of \cref{src:17.2}.

\begin{theorem}\label{src:17.5}
For the witness families of \cref{sec:src:16} and every $\epsilon>0$, the following hold, where $\eta=\gamma'/84$.
\begin{enumerate}[label=(\roman*)]
\item Infinitely many yes lengths $n$ admit no syntactically multilinear rational circuit of size $s$ and rational scalar height $b$ for the witness polynomial satisfying
\[
(b+1)s^5\le 2^{(\eta-\epsilon)n}.
\]
\item For the polynomials $P_{d,n}$ of fixed degree one has, infinitely often, the lower bound
\[
81^d(b+1)s^5>m^{(\eta-\epsilon)d}
\]
for every rational circuit of size $s$ and rational scalar height $b$ that computes $P_{d,n}$, with no restriction on the topology of the circuit.
\item A Boolean zero written as a sum of $s$ balanced products of rational factor tables whose numerators and one common denominator have at most $\lambda$ bits requires $s^4\lambda>2^{(\eta-\epsilon)n}$ infinitely often.
\end{enumerate}
The charged size $\max(s,b)$ in the circuit statements (i) and (ii) consequently has exponent at least $\eta/6$ up to slack.
\end{theorem}

The proof follows those of \cref{src:16.10,src:16.11,src:16.12}.
If small rational descriptions existed at all large yes lengths, a nondeterministic machine could guess one, check its claimed height, clear its denominators by \cref{src:17.3}, and run the verifier of \cref{src:17.4}.
The machine would decide $L$ faster than the time hierarchy allows.

\begin{proof}
We begin with (i), where $\nu=n$.
Suppose that, for some $\epsilon>0$, every sufficiently large yes length admitted a circuit as in (i).
A nondeterministic random-access machine with input $1^n$ guesses numbers $s$ and $b$ with $(b+1)s^5\le 2^{(\eta-\epsilon)n}$ and a syntactically multilinear rational circuit $C$ of size $s$.

Checking the height.
The machine verifies the scalar values of $C$ at the origin in reduced rational form, gate by gate.
It rejects if any numerator or denominator exceeds the claimed height in bits.
It keeps the least common multiple of the denominators found so far and rejects if this exceeds the claimed height.
At the end it holds $\Lambda$, and it checks all scaled numerators $\Lambda f_v(0)$ against the definition of $h_{\Q}$.
A true bound $h_{\Q}(C)\le b$ implies each of these intermediate bounds.
Indeed, every reduced denominator and every intermediate least common multiple divides $\Lambda<2^b$, and a reduced numerator is at most $\abs{\Lambda f_v(0)}<2^b$ in absolute value.
So a circuit of true height at most $b$ is not rejected.
Reduced arithmetic on the charged bits and the incremental computation of greatest common divisors and least common multiples cost $O(s(b+1))$ bit operations up to polylogarithmic factors.

Clearing denominators.
The machine converts $C$ by \cref{src:16.9} into a typed circuit on the $n$ groups $\{y_i,x_i\}$, so that $m=2$, $d=n$ and $N=2^n$.
The typed size is $O(ns)$.
The leaves created by this homogenization are rational constants of $C$ or integers, so their denominators divide $\Lambda$.
The output table lists coefficients of the homogeneous components of the output of $C$ of degrees up to $n$, and the output gate has depth at most $s$.
By \cref{src:17.3}, the scale $D=\Lambda^{sn+1}$ clears the union of the homogeneous components through degree $n$.
We have $D\le 2^{b(sn+1)}$, and the norms of these components sum to at most $(n+1)2^{b+(b+1)sn}$.
So in the coefficient version the hypotheses of \cref{src:17.4} hold with $L=O((b+1)sn+n)$.
In the evaluation version the table lists the $2^n$ Boolean values, each of which is a sum of coefficients.
This charges another factor $2^n$ in the norm, and the same order of $L$ suffices.

Running the verifier.
We apply \cref{src:17.4} with $S=O(ns)$ and $J=n^{O(1)}$.
The first term of its operation count is $n^{O(1)}s^4\,2^{(1-\eta)n}$.
The term for pairings of two products is no worse, since
\[
\frac{2+\omega'}{6}=1-\frac{1+\gamma'}{6}<1-\eta ,
\]
and the tabulation term $m^{\floor{2d/3}}\le 2^{2n/3}$ is smaller still.
The precision is $O((b+1)sn+n)$ bits.
So \cref{src:17.4} gives bit time at most
\[
n^{O(1)}(b+1)s^5\,2^{(1-\eta)n}
\]
in the multilinear case, and this includes the guess and the height check.
Under the assumed bound on $(b+1)s^5$ this is $n^{O(1)}2^{(1-\epsilon)n}$.

The hierarchy.
The same nondeterministic hierarchy argument as in \cref{sec:src:16} applies.
By \cref{src:17.4}, the machine accepts only when the guessed table is a Boolean zero of $Q_n$, whether or not the guessed circuit computes the chosen witness $D_n$.
By \cref{src:16.4} such a zero exists only at yes lengths, so no other length is accepted.
At every sufficiently large yes length some guess is accepted, and the finitely many small lengths are stored in the machine.
After the quasi-linear simulation of \cref{src:16.2}, the language $L$ would lie in $\NTIME(2^n/n^7)$, which is false.
Hence there are infinitely many yes lengths at which no circuit as in (i) exists, for the witness polynomial of $D_n$ and indeed for that of any Boolean zero of $Q_n$.

The polynomials $P_{d,n}$.
Here $\nu=dn$, the index length is $dn$, and $N=m^d$.
The machine guesses an unrestricted rational circuit of size $s$ and checks its height as before.
It applies the extraction of \cref{src:5.13}, which gives a typed circuit of size $O(3^ds)$ for the full-type part.
The leaves created by this projection are again rational constants of the circuit or integers.
The full-type part is a part of the homogeneous component of degree $d$ at the output.
So at the full-type output of degree $d$, \cref{src:17.3} supplies the scale $D=\Lambda^{sd+1}$ and a logarithmic bound $L=O((b+1)sd)$.
In \cref{src:17.4} the expansion of the fourth moment now adds the factor $(3^d)^4=81^d$.
The bit time is at most $(dn)^{O(1)}\,81^d(b+1)s^5\,m^{(1-\eta)d}$, and if $81^d(b+1)s^5\le m^{(\eta-\epsilon)d}$ held at all large yes lengths, this would be below the bound $2^{dn}/(dn)^7$ that protects $L$.
This proves (ii).

Supplied tables.
Let a Boolean zero of $Q_n$ be a sum of $s$ balanced products $g_ih_i$, where the factor tables have integer numerators over one common denominator $q$, all of at most $\lambda$ bits.
Each term contains two factors, so the square of the common denominator scales the sum to an integer table: we take $\Lambda=q$ and $D=q^2$.
Then $D\le 2^{2\lambda}$ and $\norm{DF}_1\le sN2^{2\lambda}$, so $L=O(\lambda+\log(2Ns))$.
The fourth moment needs at most $s^4$ contractions.
As in the proof of \cref{src:16.10}, guessing the partitions and the tables costs at most $n^{O(1)}s\lambda\,2^{2n/3}$ bits, and this guess cost is absorbed by the verification bound $n^{O(1)}s^4\lambda\,2^{(1-\eta)n}$.
The hierarchy argument gives (iii).

The charged size.
We have $(b+1)s^5\le 2\max(b,s)^6$ whenever $\max(b,s)\ge 1$.
So (i) gives $\max(s,b)>2^{(\eta/6-\epsilon)n}$ at infinitely many yes lengths, after the slack is adjusted.
In the same way (ii) gives $\max(s,b)>m^{(\eta/6-\epsilon)d}$ infinitely often, because $81^d$ is a constant for fixed $d$.
\end{proof}

\begin{remark}\label{src:17.2:rem1}
The constant $1/84$ comes from the argument with heavy atoms in the proof of \cref{src:17.2}, and it is not claimed to be optimal.
A sharper bound for the moment of four partitions, which replaces $1/84$ by $1/15$ in the general balanced case, has been claimed.
It would replace $\eta$ by $\gamma'/15$ throughout \cref{src:17.5} and give the exponent $\gamma'/90$ for the charged size.
That stronger constant rests on an explicit finite certificate, called a carving certificate, obtained from a larger finite case analysis.
It does not follow from the argument with heavy atoms.
This certificate is not among the files distributed with the paper; \cref{app:PK:carving} proves the reduction to it and describes it (\cref{app:PK:gap1}).
None of the lower bounds displayed here depends on it.
\end{remark}

\subsection{An obstruction to explicit witnesses}\label{sec:src:17.3}

The hard polynomials of \cref{src:17.5}, like those of \cref{sec:src:16}, have an accepting witness as their coefficient table.
The table $D_n$ is computable in $\mathsf{E}^{\NP}$, as explained in \cref{sec:src:16.5}, and we do not claim that the witness polynomials belong to $\VNP$.
It is tempting to think that this is a matter of presentation and that the main cost in the hierarchy argument is the algebraic verification.
After all, the lower bounds hold for every accepting witness, and a witness whose entries can be evaluated in time polynomial in the index length would give a much more familiar explicit polynomial.
The obstacle is logical.
If we could select such a witness uniformly in $n$, we would already have simplified the language from which the hardness was derived.

The next proposition states this for any family of witnesses that are checked by local constraints.
A table selector is a function $F(n,u)$ of the length $n$ and of an index $u\in\{0,1\}^{\nu(n)}$.
It selects, for each $n$, the table $u\mapsto F(n,u)$, and we say that the selector belongs to a set of tables if this table does.
As before, $n$ is a yes length if $1^n\in L$.

\begin{proposition}\label{src:17.6}
Let a unary language $L$ have a witness system $\mathcal{W}_n\subseteq\{0,1\}^{2^{\nu(n)}}$ whose witness length exponent $\nu(n)$ is polynomial in $n$.
Suppose $\mathcal{W}_n$ is nonempty exactly at the yes lengths, and membership of a table is specified by at most $2^{\poly(n)}$ constraints, each reading at most $\poly(n)$ table positions whose indices and local checks are computable from $(n,j)$ in polynomial time, where $j$ is the index of the constraint.
If a single uniform table selector $F(n,u)$, computable in polynomial time with oracle $A$, belongs to $\mathcal{W}_n$ at every sufficiently large yes length, then $L\in\mathsf{coNP}^A$.
\end{proposition}

\begin{proof}
If $n$ is not a yes length, then $\mathcal{W}_n$ is empty.
So at no such length can a table pass all constraints, and in particular the selected table fails at least one of them.
At every sufficiently large yes length the selected table belongs to $\mathcal{W}_n$ and passes all constraints.
Therefore membership of the unary string $1^n$ in $L$ is equivalent, except for a finite set of lengths that can be stored in the machine, to the assertion that every local constraint accepts the selected table.

The complement of $L$ is then decided as follows.
The machine guesses the index $j$ of a constraint, which has polynomially many bits.
It computes from $(n,j)$ the positions that this constraint reads and its local check.
It evaluates the polynomially many specified entries $F(n,u)$ using the oracle $A$, and it accepts if the check fails.
This is an $\NP^A$ computation, so $L\in\mathsf{coNP}^A$.
\end{proof}

The routing system of \cref{src:16.4}, which encodes a computation in quasi-linear size, is such a witness system.
Its constraints are the elementary nonnegative terms from which $Q_n$ is built, and each local term reads a constant number of entries.
The language $L$ protected by the hierarchy is not in $\NP$, since any polynomial time bound is eventually less than $2^\nu/\nu^7$.
A selector computable in polynomial time would put $L$ in $\mathsf{coNP}$ and would therefore imply $\NP\ne\mathsf{coNP}$.

The same consequence would follow if the coefficient function of the selected witness were computable with a fixed oracle $A$ from the polynomial hierarchy.
Indeed, under a collapse $\NP=\mathsf{coNP}$ the whole hierarchy equals $\NP$, so $\mathsf{coNP}^A\subseteq\NP$ and $L$ would lie in $\NP$.
For a $\#\mathsf{P}$ oracle the existence of a selector would require $\mathsf{coNP}^{\#\mathsf{P}}\not\subseteq\NP$.

The uniform quantifier is essential here.
A selector that is correct at only some infinitely many yes lengths need not decide the language, and the implication cannot be inferred in that case.

The obstruction concerns the route and is not special to the routing network of \cref{src:16.4}.
Replacing a tableau by another witness with local checks, even a proof system with perfect completeness and very local tests, does not remove it, because \cref{src:17.6} applies to every such system.
This marks the distinction between a hard object that is explicit only at the exponential level and one whose coefficients come from a small uniform verifier.
Finding a suitable selector is itself an additional task in complexity theory.

\subsection{The zero test and the choice of the hard family}\label{sec:src:17.4}

Two issues have appeared in this section, and they are logically separate.
One is the arithmetic zero test.
The other is the selection of the hard family.
A new zero test over a field, or for a class of representations, can substantially improve the first without resolving the second.

The zero test can be developed in two directions.
Over the real and complex numbers, even clearing denominators by rational height no longer addresses arbitrary constants.
One can instead use approximate certificates that are stable in a quantitative sense, if bounded pieces of the representation exist.
This is the subject of \cref{sec:src:18}.
Over finite fields positivity is completely unavailable, so the identities themselves must be verified, and sums of their squares are of no use.
Mechanisms for this are developed in \cref{sec:src:7,sec:src:8,sec:src:9,sec:src:10,sec:src:11,sec:src:12}, and \cref{sec:src:19.2,sec:src:19.3} show how they would enter a lower bound over a fixed finite field.

\section{Real and complex scalars and the cancellation of large summands}\label{sec:src:18}

The rational lower bounds of \cref{sec:src:17} charge the number of bits used to write the constants of a description.
A circuit over the complex numbers need not have rational constants at all, and then there is no bit length to charge.
Two worries arise.
It is tempting to suppose that a single transcendental constant could contain an enormous amount of useful information.
It is also conceivable that a few terms of enormous size, which nearly cancel, could evade the verifier.

We can address the first issue without any finite description of the constants.
The verifier guesses only tables of finite precision, which approximate the factor tables of a description, and it uses a Booleanity test that is stable under small errors.
The cost is then charged to the magnitude of the entries of the factor tables and no longer to their bit length.
This is done in \cref{sec:src:18.1}, and the resulting lower bound is \cref{src:18.2}.

The second issue is a different mathematical question.
It concerns how the sizes of the summands change when we replace one decomposition of low rank by another.
In \cref{sec:src:18.2} we show that a huge summand of low rank can be eliminated when only two partitions are involved: a part of the other summand is moved into it, after which both summands are bounded in terms of their sum.
For more partitions the known cost of this procedure, measured in rank, is too high for the verifier of \cref{src:18.2}, and we explain why at the end of the section.

\subsection{A stable certificate over the real numbers}\label{sec:src:18.1}

We use the admissible quadratic product systems $Q_n$ constructed in \cref{sec:src:16}.
On Boolean tables their value is a nonnegative integer, and the value zero certifies an accepting computation.
A verifier that holds only an approximation $F$ of a Boolean table cannot test the equations $B_4(F)=0$ and $Q(F)=0$, since these need not hold for an approximation.
It can test that both values are small.
The next lemma fixes two thresholds for which this is enough.
A table that passes the test rounds to a Boolean zero of $Q$, and every table that is close enough to a Boolean zero passes.

The notation is as follows.
Let $Q$ be an admissible quadratic product system as in \eqref{eq:src:16.1}.
We denote the number of coordinates of its tables by $N$ and the charged number of its quadratic and linear terms by $J\ge 1$.
For a real table $F$ let $\widehat{F}$ be the Boolean table obtained by rounding each entry of $F$ to its nearer point of $\{0,1\}$.
As in \cref{src:17.1} we write $B_4(F)=\sum_u(F_u^2-F_u)^2$.

\begin{lemma}\label{src:18.1}
Set $\theta=2^{-12}J^{-2}N^{-3}$ and $\varepsilon=2^{-7}J^{-1}N^{-2}$.
If $B_4(F)\le\theta$ and $Q(F)\le 1/4$, then $Q(\widehat{F})=0$.
Conversely, if $w$ is a Boolean zero of $Q$ and $\norm{F-w}_\infty\le\varepsilon$, then $B_4(F)\le\theta$ and $Q(F)\le 1/16$.
\end{lemma}

\begin{proof}
Rounding.
Let $x$ be a real number.
The numbers $\abs{x}$ and $\abs{x-1}$ have sum at least one, so the larger of them is at least $1/2$, and the smaller is the distance of $x$ to $\{0,1\}$.
So the absolute value of $x(x-1)$ is at least half the distance of $x$ to $\{0,1\}$.
Squaring and summing over the entries gives
\[
\norm{F-\widehat{F}}_2^2\le 4B_4(F).
\]
Write $\Delta=F-\widehat{F}$.

The change of $Q$.
For a zero-one matrix $\rho$ in the product system, the change of its quadratic term between $\widehat{F}$ and $F=\widehat{F}+\Delta$ is
\[
\langle\Delta,\rho\widehat{F}\rangle+\langle\widehat{F},\rho\Delta\rangle+\langle\Delta,\rho\Delta\rangle .
\]
The table $\widehat{F}$ is Boolean and $\rho$ has $N$ rows and $N$ columns with entries zero and one.
So each of the first two terms has absolute value at most $N\norm{\Delta}_1$, and the third has absolute value at most $\norm{\Delta}_1^2$.
If $\norm{\Delta}_1\le 1$, the magnitude of the change is therefore at most $(2N+1)\norm{\Delta}_1$.
A linear term $\langle\,\cdot\,,\lambda\rangle$ with a zero-one vector $\lambda$ changes by at most $\norm{\Delta}_1$.
The system has $J$ quadratic and $J$ linear terms, and their integer weights are bounded by two in absolute value.
So the entire change satisfies
\begin{equation}\label{eq:S20:change}
\abs{Q(F)-Q(\widehat{F})}\le 2J(2N+2)\norm{\Delta}_1\qquad\text{if }\norm{\Delta}_1\le 1 .
\end{equation}

The first claim.
Assume $B_4(F)\le\theta$ and $Q(F)\le 1/4$.
By the Cauchy--Schwarz inequality and the rounding bound, under the quartic threshold
\[
\norm{\Delta}_1\le\sqrt{N}\,\norm{\Delta}_2\le 2\sqrt{N\theta}=2^{-5}J^{-1}N^{-1}.
\]
This is at most one, and \eqref{eq:S20:change} bounds the change by $(4N+4)/(32N)\le 1/4$.
So $Q(\widehat{F})\le 1/2$.
The number $Q(\widehat{F})$ is an integer, because $\widehat{F}$ is Boolean and the weights are integers, and it is nonnegative, because the system is admissible.
This nonnegative integer must be zero.

The converse.
Let $w$ be a Boolean zero of $Q$ with $\norm{F-w}_\infty\le\varepsilon$.
Since $\varepsilon<1/2$, rounding gives $\widehat{F}=w$.
Every entry satisfies $\abs{F_u^2-F_u}=\abs{F_u}\,\abs{F_u-1}\le\varepsilon(1+\varepsilon)\le 2\varepsilon$.
Therefore
\[
B_4(F)\le 4N\varepsilon^2=\theta .
\]
Moreover $\norm{\Delta}_1\le N\varepsilon=2^{-7}J^{-1}N^{-1}\le 1$, and the same change bound \eqref{eq:S20:change} gives $\abs{Q(F)-Q(w)}\le(4N+4)/(128N)\le 1/16$.
Since $Q(w)=0$, we get $Q(F)\le 1/16$.
\end{proof}

With this stable test, the hierarchy argument applies to descriptions whose constants are arbitrary real or complex numbers.
We return to the setting of \cref{src:16.10}: $\nu=n$, the tables live on $\{0,1\}^n$, and $N=2^n$.
The description is a sum of $s$ balanced products that need only approximate a witness.
What is charged is $s$ and the logarithm $\lambda$ of the largest magnitude of an entry of a factor table.
The theorem has a second form in terms of ranks.
There the approximating table is a sum of components $F_\pi$, one for each balanced cut $\pi$ of the coordinates, the number $r_\pi$ is the rank of $F_\pi$ as a matrix across $\pi$, and $\norm{F_\pi}_2$ is the Euclidean norm of the table $F_\pi$, which is the Frobenius norm of that matrix.

\begin{theorem}\label{src:18.2}
Let $\gamma'=3-\omega'>0$ be as in \cref{src:17.2}, and put $\eta=\gamma'/84$.
For each fixed $\delta>0$ there are infinitely many yes lengths of the witness language such that every Boolean zero $w$ of $Q_n$ has the following property: if a sum of $s$ balanced real products approximates $w$ to entrywise error $2^{-3n}$, with each factor entry of magnitude at most $2^\lambda$, $\lambda\ge 1$, then
\[
s^4(\lambda+1)>2^{(\eta-\delta)n}.
\]
For complex products use $2s$ in place of $s$.
Equivalently, for real components $F_\pi$ of ranks $r_\pi$ across their respective balanced cuts, the product of $\bigl(\sum_\pi r_\pi\bigr)^4$ and $\log_2\bigl(2+\max_\pi\norm{F_\pi}_2\bigr)$ exceeds this threshold, up to fixed factors in the slack.
The same proof works on $d$ slots of size $2^n$ with $dn$ replacing $n$.
\end{theorem}

The proof is the guess and check argument of \cref{src:16.10}, with two changes.
The machine guesses rounded factor tables with finitely many binary digits, and it accepts on the two inequalities of \cref{src:18.1} in place of two equations.
The cost of the quartic test is controlled by \cref{src:17.2}, as in \cref{src:17.5}.

\begin{proof}
Suppose the lower bound failed at every sufficiently large yes length, for some fixed slack $\delta$.
Then at each such length $n$ some Boolean zero $w$ of $Q_n$ is approximated to entrywise error $2^{-3n}$ by a sum $\sum_{i\le s}g_ih_i$ of balanced real products with factor entries of magnitude at most $2^\lambda$ and with $s^4(\lambda+1)\le 2^{(\eta-\delta)n}$.

The guess.
A nondeterministic machine guesses $s$, the integer $\ceil{\lambda}$, the splits, and dyadic approximations to the factor tables with $P$ binary digits after the point, where
\[
P=\ceil{\lambda}+3n+\ceil{\log_2(s+1)}+\ceil{\log_2(J+1)}+12 .
\]
Their magnitudes can be bounded by $2^\lambda+1$.
Rounding an entry to $P$ digits changes it by at most $2^{-P}$.
So rounding each factor changes one product by at most
\[
2^{-P}(2^\lambda+1)+2^\lambda\,2^{-P}\le 2^{\lambda+2-P}
\]
per entry, and it changes the sum of the $s$ products by at most $s\,2^{\lambda+2-P}\le 2^{-3n-10}$ per entry.
Let $\widetilde{F}$ denote the guessed sum.
For the rounding of the description above, $\norm{\widetilde{F}-w}_\infty\le 2^{-3n}+2^{-3n-10}$.
Here $N=2^n$ and $J=n^{O(1)}$, so this is at most $\varepsilon=2^{-7}J^{-1}2^{-2n}$ once $n$ is large.
Thus the guessed sum $\widetilde{F}$ is within $\varepsilon$ of a witness at all sufficiently large yes lengths, and the original approximation error $2^{-3n}$ is also absorbed.

The test.
The machine computes $B_4(\widetilde{F})$ and $Q(\widetilde{F})$ exactly and checks the two inequalities $B_4(\widetilde{F})\le\theta$ and $Q(\widetilde{F})\le 1/4$ of \cref{src:18.1}.
By the first part of that lemma, every accepting guess rounds to a Boolean zero of $Q_n$, and by \cref{src:16.4} such a zero exists only at yes lengths.
So no length outside the language can be accepted.
By the second part, the rounded description above passes at every sufficiently large yes length.

The cost.
The quartic test is the sum of its second, third and fourth moments with coefficients $1$, $-2$, $1$.
The fourth moment has at most $s^4$ quadruples of terms, and the contraction of \cref{src:17.2} bounds each by $O(N^{1-\eta})$ operations.
Repeated or constant balanced factors handle the lower moments, as explained after \cref{src:17.2}.
The quadratic system $Q_n$ uses the contraction over four cells of \cref{src:16.5}, as in \cref{src:16.7}.
To compute exactly, the machine scales all tables by the known dyadic denominators and computes the required integers at a modulus that is larger than twice their certified magnitudes and coprime to the denominator $D_0$ of \cref{src:16.5}.
These integers have $O(\lambda+n+\log(s+1))$ bits.
The factor lists that are guessed and read have length at most $2^{2n/3}$.
With near-linear integer arithmetic, the total verification time is
\[
n^{O(1)}s^4(\lambda+n+1)N^{1-\eta},
\]
with the relevant logarithms of bit lengths absorbed in the factor $n^{O(1)}$.

The hierarchy.
Under the assumed bound on $s^4(\lambda+1)$ this time is $n^{O(1)}2^{(1-\delta)n}$.
The hypothesized small descriptions would therefore decide the witness language in a time that contradicts the hierarchy used in \cref{src:16.10}.
As there, the argument gives infinitely many hard yes lengths.

Components.
For a real matrix component $F_\pi$ of rank $r_\pi$ across its cut, take its singular value decomposition, with unit left singular vectors and with right singular vectors scaled by the singular values.
This writes $F_\pi$ as a sum of $r_\pi$ balanced real products across the cut $\pi$.
Each left entry is at most one in absolute value, and each right entry is at most a singular value, hence at most the Frobenius norm $\norm{F_\pi}_2$ of the component.
Thus arbitrary scaling and cancellations within the component of one cut have been removed.
The sum of the components is a sum of $s=\sum_\pi r_\pi$ balanced real products with factor entries of magnitude at most $\max(1,\max_\pi\norm{F_\pi}_2)$, and the first statement applies with $\lambda+1\le 2\log_2(2+\max_\pi\norm{F_\pi}_2)$.
In the other direction, the products of a description that share a cut $\pi$ add up to a component whose rank is at most their number and whose norm is at most $s\sqrt{N}\,2^{2\lambda}$.
So the second form implies the first up to a factor polynomial in $n$, which the slack absorbs.

Complex products.
The witness $w$ is real, so the real part of a complex approximation approximates $w$ at least as well.
Taking the real part of a complex product of rank one needs two real products of rank one, since $\operatorname{Re}(gh)=\operatorname{Re}(g)\operatorname{Re}(h)-\operatorname{Im}(g)\operatorname{Im}(h)$, with the same split and the same magnitude control.
Apply the real estimate with $2s$ products.

Slots.
For tables on $d$ slots of size $2^n$, use the witness family with $\nu=dn$.
The proof is the same with $dn$ in place of $n$.
\end{proof}

\begin{remark}\label{src:18.1:rem1}
The proof just given uses the elementary constant $1/84$ of \cref{src:17.2} for four partitions, and not the sharper constant discussed in \cref{src:17.2:rem1}.
Larger exponents have been claimed, namely $\gamma'/15$ for general balance and $\gamma'/8$ for exact balance.
They require the separately specified proof and certificate mentioned in \cref{src:17.2:rem1}.
Those statements and their dependencies are set out in \cref{app:PK:exponents}.
They do not replace the estimate proved here.
\end{remark}

\begin{remark}\label{src:18.1:rem2}
The magnitude resource is much weaker than the resource of \cref{sec:src:17}, which charges the bit size of rational constants.
The constants need not themselves have any short exact representation.

The theorem also applies to circuits, and we sketch how.
Take a syntactically multilinear complex circuit of size $s$ in which every subcircuit that computes a scalar has been collapsed to a leaf, and let the scalars have magnitude at most $2^b$.
A parse tree of the circuit chooses one child at every sum gate and both children at every product gate, and the output is the sum, over all parse trees, of the product of the leaves.
Each gate with nonempty variable support occurs at most once in any parse tree, since two occurrences below a product would share a variable.
So there are at most $2^s$ parse trees and at most $s+1$ leaf factors per tree.
This bounds the coefficient mass, the sum of the absolute values of the coefficients, by $2^{O((b+1)s)}$ for scalar magnitudes $2^b$.
The factor tables of the balanced products that \cref{src:16.6} extracts at the frontier have comparable logarithmic magnitude, with polynomial padding of the groups.
Thus \cref{src:18.2} also yields an inequality between size and magnitude with the fifth power of the size for complex circuits, with the exponent $\eta$ proved here.

The complete proof for circuits is given in \cref{app:PK:circuits}.
The variants for unrestricted topology with a charge on the magnitude of the constant terms, for branching programs, and for border circuits with a Laurent parameter follow the same verification mechanism.
They are treated in \cref{app:PK:variants}.
\end{remark}

\subsection{Elimination of a huge summand of low rank}\label{sec:src:18.2}

The next obstacle is whether small rank forces a decomposition of small magnitude.
\Cref{src:18.2} charges the logarithm of the norms of the components, and these norms may be huge although the sum of the components approximates a Boolean table.
Suppose $w=F+H$, where $F$ has low rank across one cut.
If $F$ and $H$ are huge but nearly cancel, their large components need not be approximable individually by data of bounded rank.
We can instead change the decomposition.
We transfer a part of $H$, which we call a skeleton, into $F$, and this leaves two bounded components.
The price is that the bound on the rank of the first component doubles.

We fix the notation.
A bipartition of the coordinates turns a real or complex table into a matrix, with rows indexed by the coordinates on one side and columns by those on the other.
Rank is the rank of this matrix.
For a matrix $M$ we write $\norm{M}_{\max}$ for the largest absolute value of an entry, $\norm{M}_{\mathrm{op}}$ for the operator norm, which is the largest singular value, and $\norm{M}_2$ for the Euclidean norm of the table, which is the Frobenius norm of the matrix.
The $k$-th largest singular value is $\sigma_k(M)$, and $\sigma_{\min}$ denotes the smallest singular value of a square matrix.
For sets $I$ of rows and $J$ of columns, $H[I,J]$ is the submatrix on these rows and columns, and a colon in place of $I$ or $J$ means all rows or all columns.
A skeleton of $H$ is a matrix of the form $H[:,J]\,G^{-1}H[I,:]$ with $G=H[I,J]$ invertible.
It is assembled from the columns $J$ and the rows $I$ of $H$.
In the lemma the submatrix $G$ is chosen with determinant of maximal absolute value, that is, of maximal volume.

\begin{lemma}\label{src:18.3}
Across any bipartition, let $w=F+H$ and $\rank F\le r$, $r\ge 1$.
There is a skeleton $\widetilde{H}$ of rank at most $r$, assembled from at most $r$ rows and columns of $H$, such that
\[
\norm{H-\widetilde{H}}_{\max}\le(r+1)\norm{w}_{\mathrm{op}},\qquad \rank(F+\widetilde{H})\le 2r .
\]
Consequently both $H-\widetilde{H}$ and $F+\widetilde{H}$ have Frobenius norm at most $(r+2)\sqrt{N}\,\norm{w}_2$, for $N$ entries in the whole table.
\end{lemma}

The new decomposition is $w=(F+\widetilde{H})+(H-\widetilde{H})$.
The point of the lemma is that the error $H-\widetilde{H}$ of the skeleton is bounded in terms of $w$ alone.
The reason is that $H$ differs from $w$ by a matrix of rank at most $r$, so its singular values beyond the $r$-th are at most $\norm{w}_{\mathrm{op}}$, and a skeleton of maximal volume has an error comparable to the $(r+1)$-st singular value.

\begin{proof}
If $\rank H<r$, we use an exact skeleton of that rank.
Let $k=\rank H$.
If $k=0$ we take $\widetilde{H}=0$.
Otherwise we choose $k$ rows $I$ and $k$ columns $J$ with $G=H[I,J]$ invertible, and then $H[:,J]\,G^{-1}H[I,:]$ equals $H$, because every row of $H$ is a combination of the rows $I$.
So $\widetilde{H}=H$, the error is zero, and $\rank(F+\widetilde{H})\le r+k<2r$.

Otherwise $\rank H\ge r$.
Select an $r\times r$ submatrix $G=H[I,J]$ of maximal nonzero absolute determinant and set
\[
\widetilde{H}=H[:,J]\,G^{-1}H[I,:].
\]
It has rank at most $r$.
It agrees with $H$ on the selected rows and columns, since $\widetilde{H}[I,:]=GG^{-1}H[I,:]$ and $\widetilde{H}[:,J]=H[:,J]\,G^{-1}G$.

For any remaining position $(i,j)$, append its row and column to form a square block $B=H[I\cup\{i\},J\cup\{j\}]$ of order $r+1$.
The skeleton error at that position,
\[
e=H[i,j]-\widetilde{H}[i,j]=H[i,j]-H[i,J]\,G^{-1}H[I,j],
\]
is the Schur complement of $G$ in $B$, so $\det B=e\det G$.
Suppose $e\ne 0$.
Then $B$ is invertible, and every entry of $B^{-1}$ is, up to sign, the determinant of an $r\times r$ submatrix of $B$ divided by $\det B$.
Such a submatrix is also an $r\times r$ submatrix of $H$, so by the maximality of $G$ its determinant is at most $\abs{\det G}$ in absolute value.
Thus cofactor maximality makes every entry of $B^{-1}$ at most $\abs{\det G}/\abs{\det B}=1/\abs{e}$ in absolute value.
The operator norm of a square matrix of order $r+1$ is at most $r+1$ times its largest entry, so $\norm{B^{-1}}_{\mathrm{op}}\le(r+1)/\abs{e}$ and $\sigma_{\min}(B)=1/\norm{B^{-1}}_{\mathrm{op}}\ge\abs{e}/(r+1)$.
Hence
\[
\abs{e}\le(r+1)\,\sigma_{\min}(B)\le(r+1)\,\sigma_{r+1}(H)\le(r+1)\norm{w}_{\mathrm{op}} .
\]
The middle inequality holds because $B$ is a submatrix of $H$ of order $r+1$, and singular values do not increase when one passes to a submatrix.
The last inequality follows by subtracting the matrix $F$ of rank at most $r$.
Indeed, $\sigma_{r+1}(H)$ is the distance in operator norm from $H$ to the matrices of rank at most $r$, the matrix $-F$ is one of these, and $H-(-F)=w$.
At the positions in the selected rows and columns the error is zero.
This proves the error bound, and the bound is independent of the sizes of the original summands.

The rank and norm conclusions are immediate.
We have $\rank(F+\widetilde{H})\le\rank F+\rank\widetilde{H}\le 2r$.
The operator norm is at most the Euclidean norm, so every entry of $H-\widetilde{H}$ is at most $(r+1)\norm{w}_2$ in absolute value, and the Frobenius norm of $H-\widetilde{H}$ is at most $(r+1)\sqrt{N}\,\norm{w}_2$.
Since $F+\widetilde{H}=w-(H-\widetilde{H})$, its Frobenius norm is at most $\norm{w}_2+(r+1)\sqrt{N}\,\norm{w}_2\le(r+2)\sqrt{N}\,\norm{w}_2$.
\end{proof}

The lemma concerns one cut.
In a description with several partitions, the skeleton moved into $F$ must still have low rank across the cut of $H$ for the new description to be of the same kind.
For two crossing partitions this can be arranged.
In the next proposition the coordinates are divided into four cells, numbered $1$ to $4$.
The first component has low rank across the cut that separates cells $1,2$ from cells $3,4$, written $12\mid 34$, and the second across the cut $13\mid 24$.

\begin{proposition}\label{src:18.4}
On four cells, suppose $w=F_1+F_2$ has component ranks at most $r$ across $12\mid 34$ and $r'$ across $13\mid 24$, respectively.
There is a representation over the same two cuts with ranks at most $2r$ and $r'+r^2(r')^2$, both component norms at most $(r+2)\sqrt{N}\,\norm{w}_2$.
\end{proposition}

\begin{proof}
Apply \cref{src:18.3} with $F=F_1$ and $H=F_2$ using the first cut $12\mid 34$.
Write $F_2=\sum_{k\le r'}\alpha_k\beta_k$, where $\alpha_k$ depends on cells $1$ and $3$ and $\beta_k$ on cells $2$ and $4$.
A column of $H$ across the first cut is obtained by fixing the indices of cells $3$ and $4$.
So each selected column of $H$ is a sum of $r'$ products of a function on cell $1$ and a function on cell $2$, obtained by fixing the other two indices in the representation of $F_2$.
There are at most $r$ selected columns.
Thus all selected columns lie in $U_1\otimes U_2$, where $U_1$ is a space of functions on cell $1$, $U_2$ a space of functions on cell $2$, and each has dimension at most $rr'$.
Likewise the selected rows lie in $U_3\otimes U_4$ with the same bound on the individual dimensions.
The skeleton $\widetilde{H}$ is a combination of products of a selected column and a selected row, so it lies in the tensor product of these four spaces.
Regrouped as $(U_1\otimes U_3)\otimes(U_2\otimes U_4)$, this shows that its rank across the second cut $13\mid 24$ is at most $(rr')^2=r^2(r')^2$.

Transfer the skeleton from $F_2$ to $F_1$.
The new representation is $w=(F_1+\widetilde{H})+(F_2-\widetilde{H})$.
The first component has rank at most $2r$ across $12\mid 34$ by \cref{src:18.3}, and the second has rank at most $r'+r^2(r')^2$ across $13\mid 24$.
The norm bound is that of \cref{src:18.3}.
\end{proof}

\begin{remark}\label{src:18.2:rem1}
A more general argument treats a bounded core of several crossing cuts.
It iterates the elimination of \cref{src:18.3} on the atoms of the common refinement of the cuts, restricting, peeling off blocks that consist of a single atom, and sometimes introducing new balanced cuts.
Its cost in rank is severe: the exponent $e(m)$ that this argument gives for $m$ atoms satisfies
\[
e(1)=1,\qquad e(m)=\bigl(4^{2^m}+1\bigr)\bigl(e(m-1)+1\bigr)+m+2 .
\]
The argument is useful when the crossing core has bounded size before the input length grows.
It is given in full in \cref{app:PM:core}.
At that quantitative cost it is not a route to an unrestricted lower bound against polynomial size.
Estimates for slabs of two and of three cuts improve particular configurations considerably.
The proofs, the hypotheses of positive rank, the thresholds and the counts of stars are given in \cref{app:PK:slabs}.
They are not interchangeable with a quantitative bound for every star on five cells.

To see why the cost is decisive, recall that \cref{src:18.2} tolerates a growth exponent $a$ of the rank and a growth exponent $b$ of the logarithmic magnitude only when $4a+b<\eta$.
A proof of compactness or of closedness in finite dimension does not by itself meet this inequality.
\end{remark}

\section{A rational alternative for the permanent and conditional consequences over a finite field}\label{sec:src:19}

The lower bounds of \cref{sec:src:16,sec:src:17,sec:src:18} hold for witness polynomials that are constructed for the purpose.
They say nothing about a fixed family such as the permanent, and \cref{sec:src:17.3} explains why the witness cannot simply be replaced by an explicit one.
In this section we ask what the verification methods of this paper give for fixed families.
The answers have a weaker logical form.
Each consequence is a disjunction, in which we do not decide which branch holds, or an implication from hypotheses that are not established here.

The mechanism is the same in all of them.
A fast nondeterministic algorithm that certifies the unsatisfiability of Boolean circuits implies a Boolean circuit lower bound.
To certify that a circuit is unsatisfiable, the algorithm guesses a short algebraic description of the truth table of every gate, and it verifies the equations that relate the table of a gate to the tables of its inputs.
Short descriptions exist for all circuits if one universal polynomial family is easy to compute.
So either that family is hard, which is an arithmetic lower bound, or the algorithm is fast, which gives the Boolean lower bound.

Over the rationals the verifier is the moment algorithm of \cref{src:5.17}, and the universal family can be replaced by the permanent.
The result is \cref{src:19.2} in \cref{sec:src:19.1}.
It says that either $\NEXP\not\subseteq\Ppoly$, or a resource of rational circuits for the permanent, which charges the encoding length and the formal degree, exceeds $2^{m^\delta}$ at infinitely many dimensions $m$.

Over a fixed finite field there is no positivity, and the gate equations must be verified as identities.
\Cref{sec:src:19.2} reduces the equation of an AND gate to two statements that an entrywise product of supplied tables vanishes.
\Cref{sec:src:19.3} then states, in the framework of Chukhin, Gajulapalli, Golovnev and Mihajlin \cite{CGGM26}, what follows from two separate hypotheses: verifiers of a given cost, and honest descriptions of a given size.
The conclusion, \cref{src:19.5}, is again an alternative between a Boolean and an arithmetic lower bound, now with explicit exponents.

The hypothesis on honest descriptions is not known to hold.
\Cref{sec:src:19.4} shows that it is a mathematical problem and not a formality.
There \cref{src:19.6} constructs functions with branching programs of polynomial size whose truth tables have almost full rank across every cut of the input bits, even after every invertible affine change of these bits.

These alternatives were formulated before two manuscripts announced proofs that $\VP\neq\VNP$ over every field \cite{ClaudeVP26,OpenAIVP26}.
If the separation holds over the field in question, an alternative whose arithmetic branch says that a complete family of $\VNP$ has no circuits of polynomial size is decided by that branch, and it then gives no information on Boolean circuits.
This concerns the statements over a fixed finite field in \cref{sec:src:19.3}.
It does not concern \cref{src:19.2}.
The arithmetic branch there asks for a bound $2^{m^\delta}$ on a resource of the permanent, and the bounds proved in those manuscripts are quasipolynomial.
So that alternative now relates the Boolean question to the distance between quasipolynomial and exponential lower bounds for the permanent.

\subsection{A rational alternative for the permanent}\label{sec:src:19.1}

The arithmetic branch of the alternative is measured in a resource that we now define.
A rational circuit can be small and still compute with very long numbers, for instance by squaring a constant many times.
Our verifier works with the numbers that occur, so it cannot afford such circuits, and a count of gates alone would not exclude them.
We therefore charge two quantities.
One is the length of the binary encoding of the circuit.
The other is its complete formal degree in the sense of \cref{src:5.1}: this degree is one at every leaf, the maximum of the degrees of the children at a linear gate, and their sum at a product.

\begin{definition}\label{src:19.1:def1}
For an exact rational polynomial $F$ define
\[
\mathcal{R}_{\Q}(F)=\min_{C:\,F=F_C}\max\{\text{binary encoding of }C,\ \text{complete formal degree of }C\}.
\]
The minimum is over the division-free circuits $C$ with rational constants whose output polynomial $F_C$ equals $F$.
We call $\mathcal{R}_{\Q}(F)$ the rational resource of $F$.
\end{definition}

There is no restriction on sharing, cancellation or reuse of variables in these circuits.
The degree resource here counts scalar leaves at degree one, not zero.
So a circuit that squares a constant $k$ times has complete formal degree $2^k$.
This prevents a very short calculation by repeated squaring from hiding numbers whose length is not charged.

The alternative rests on two classical results, which we quote in the form we use.

\begin{theorem}[{\cite[Theorem 1.1]{Wil13} and \cite[proof of Theorem 2.10]{Bur06}}]\label{src:19.1}
\begin{enumerate}[label=(\roman*)]
\item The co-nondeterministic circuit satisfiability theorem of Williams \cite[Theorem 1.1]{Wil13} implies $\NEXP\not\subseteq\Ppoly$ from an algorithm for Circuit-UNSAT with a superpolynomial saving over exhaustive search for every fixed polynomial size bound.
\item The constant-free $\VNP$ completeness construction yields, for every family in $\VNP^0$, projections of permanents of polynomial size with bounded rational substitution constants; see B\"urgisser \cite[proof of Theorem 2.10]{Bur06}.
\end{enumerate}
\end{theorem}

In part (i), Circuit-UNSAT is the problem of recognizing the Boolean circuits that have no satisfying assignment.
The algorithm may be nondeterministic.
Exhaustive search over the $n$ inputs takes time $2^n$ up to a polynomial factor, and the algorithm must be faster by a factor that is superpolynomial in $n$, for circuits of size $n^k$ and each fixed $k$.
Below, the running time will be $2^{3n/4}$.
In part (ii), $\VNP^0$ is the constant-free version of $\VNP$.
A projection replaces the entries of the matrix by variables or constants, and the constants that occur are rational numbers of bounded bit length.

The next theorem is the alternative.
Its first branch is a Boolean lower bound.
Its second branch says that the rational resource of the $m\times m$ permanent $\per_m$ exceeds a stretched exponential $2^{m^\delta}$ at infinitely many dimensions.
The theorem is stated relative to \cref{src:5.17}.
Its proof uses the moment algorithm of that theorem as a verifier, and that algorithm in turn rests on the imported contraction results of \cref{sec:src:5.2}.

\begin{headline}
\begin{theorem}\label{src:19.2}
Relative to the exact integer moment engine of \cref{src:5.17}, either
\[
\NEXP\not\subseteq\Ppoly,
\]
or there is a fixed $\delta>0$ for which
\[
\mathcal{R}_{\Q}(\per_m)>2^{m^\delta}
\]
for infinitely many $m$.
In particular this is not just a disjunction with the failure of rational circuits of polynomial size; the resource in its second branch cannot stay below every bound $2^{m^\delta}$, $\delta>0$, at all large dimensions.
\end{theorem}
\end{headline}

The theorem does not decide which of the two branches holds.
What the proof establishes is an implication: if for every $\delta>0$ the bound $\mathcal{R}_{\Q}(\per_m)\le 2^{m^\delta}$ holds for all sufficiently large $m$, then $\NEXP\not\subseteq\Ppoly$.

The proof builds a nondeterministic algorithm for Circuit-UNSAT.
The algorithm guesses, for every gate of the given circuit, a rational description of its truth table, and it verifies the gate equations with the moments of \cref{src:5.17}.
The verifier is sound for all guesses.
If the second branch fails, the permanent has rational circuits of small resource, and so does a universal family in $\VNP^0$ that contains the truth tables of all circuits of a given polynomial size.
From these one obtains honest descriptions that are small enough for the algorithm to run in time $2^{3n/4}$.
The order in which the constants are chosen is the delicate point.

\begin{proof}
Step 1: a verifier for supplied gate tables.
Let a Boolean circuit over the basis of AND and NOT gates be given, with $n$ inputs and $s$ gates.
Group the $n$ Boolean inputs into $d=\ceil{n/b}$ blocks of a constant number $b$ of bits, ignoring at most $b-1$ padding bits.
A block takes its values in an alphabet of size $m_0=2^b$.
Each gate truth table is then a table on $d$ groups of size $m_0$, and it is represented by its native set-multilinear coefficient polynomial
\[
\sum_a R_v(a)\prod_{i=1}^d X_{i,a_i},
\]
where $R_v(a)\in\{0,1\}$ is the value of the gate $v$ on the assignment $a$, and $a_i$ is the value of the $i$-th block.

The verifier is given a rational description for each gate $v$.
It consists of an integer typed numerator $A_v$, which is a syntactically set-multilinear integer circuit of full type, and a nonzero scalar denominator $c_v$.
The claim is that the table of $A_v$ divided by $c_v$ is the truth table of $v$.
Let $R$ bound the binary encoding and the complete formal degree of the supplied circuits.
Rational clearing, \cref{src:5.14}, and the height bound in terms of the complete formal degree, \cref{src:5.1}, bound the heights of the numerators and denominators that the verifier checks polynomially in the resource $R$.

The verifier clears the scalar denominators in every gate equality, including at a product.
The equalities become
\begin{align*}
A_v[u]&=c_v\,R_v(u)&&\text{at a known input or constant leaf } v,\\
c_a\,A_v[u]&=c_v\,(c_a-A_a[u])&&\text{at a NOT gate } v=\neg a,\\
c_ac_b\,A_v[u]&=c_v\,A_a[u]\,A_b[u]&&\text{at an AND gate } v=a\wedge b,\\
A_{\mathrm{out}}[u]&=0&&\text{at the output.}
\end{align*}
Both sides are tables of integers.
As in \cref{src:5.18}, the verifier tests, for each equality, the sum over $u$ of the squared integer residuals.
At an AND gate this sum is
\[
(c_ac_b)^2H_2(A_v,A_v)-2c_ac_bc_v\,H_3(A_v,A_a,A_b)+c_v^2\,H_4(A_a,A_a,A_b,A_b)
\]
in the notation of \eqref{eq:src:5.8}, and the other equalities need moments of order at most two.
These moments of fixed order are computed exactly by \cref{src:5.17}.
A sum of squares of integers vanishes only if every term vanishes.
The verifier also checks explicitly that the denominators are nonzero.

For every guess, a passing verifier implies that $A_v/c_v$ is the truth table at every gate $v$, by topological induction: if this holds at the inputs of a gate, the equality at the gate and the nonzero denominators force it at the gate.
The final zero check thus certifies that the circuit is unsatisfiable.

Step 2: the running time.
For each fixed $\varepsilon>0$ the time of the verifier can be bounded by
\[
2^{\varepsilon n}(R+n+s)^{C_\varepsilon},
\]
where $s$ is the Boolean circuit size.
The polynomial exponent $C_\varepsilon$ can be chosen independently of $b$.
Indeed, \cref{src:5.17} computes a typed moment in time $2^{\varepsilon' d\log(2m_0)}(S+d+L+m_0)^{C}$ for every fixed $\varepsilon'>0$, with an exponent $C$ that depends on $\varepsilon'$ and on the order of the moment and not on the alphabet size $m_0$.
In this bound we choose the exponential constant $\varepsilon'$ sufficiently small to absorb
\[
d\log(2m_0)\le n(1+1/b)+O(b);
\]
since $1+1/b\le 2$, the choice $\varepsilon'=\varepsilon/2$ works for every $b$.
The remaining term $O(b)$ in the exponent and the constant $m_0=2^b$ are included in a prefactor that depends on $b$ and not on $n$.
This order of choices matters below.

Step 3: a universal family.
Fix a Boolean size exponent $k$.
Let a bit string $c$ of polynomial length $\ell$ encode the $n$-input circuits of size at most $n^k$, and let $\operatorname{Eval}(c,a)\in\{0,1\}$ be the value of the circuit encoded by $c$ on the assignment $a$, with invalid encodings returning zero.
Define one universal coefficient family for that cap:
\[
U^{(b)}_{n,k}(Y,X)=\sum_{c,a}\operatorname{Eval}(c,a)\prod_{j=1}^{\ell}Y_{j,c_j}\prod_{i=1}^{d}X_{i,a_i}.
\]
Here $Y$ has the two variables $Y_{j,0}$, $Y_{j,1}$ for each bit $j$ of the encoding, and $X$ has the variables of Step 1.
Its size parameter, variable count and degree are polynomial in $n$ for fixed $b$, $k$.

The family is in constant-free $\VNP$.
To see this, add Boolean variables for the wires of an evaluator of polynomial size for $\operatorname{Eval}$, multiply the local consistency indicators of the wires, which have constant degree, and attach the displayed selector monomials.
There is exactly one consistent wire extension for each pair $(c,a)$, so summing over the wires introduces no spurious multiplicities.
The selectors for a block of $b$ bits, which pick the variable $X_{i,a_i}$ from the bits of $a_i$, have expressions of constant size for fixed $b$ and use only $0$, $1$, $-1$ as scalar leaves.

Step 4: small circuits for the universal family.
Suppose that the permanent fails the second alternative of the theorem.
The negation of that alternative is the eventual bound $\mathcal{R}_{\Q}(\per_m)\le 2^{m^\delta}$ for every $\delta>0$.
We claim that the constant-free projection in \cref{src:19.1}(ii) then supplies, for every fixed $k$, $b$ and every fixed $\eta>0$, circuits for $U^{(b)}_{n,k}$ of resource at most $2^{\eta n}$ for all sufficiently large $n$.
Indeed, the family is a projection of permanents whose dimensions are polynomial in $n$.
A projection uses constants of bounded bit length, and it cannot increase the complete formal degree, since it replaces leaves by leaves.
It remains to choose $\delta$ sufficiently small for each such projection: if the dimension is at most $n^q$, any $\delta<1/q$ gives resource $2^{o(n)}$.

Step 5: honest certificates.
Specialize the $Y$ groups to select any one circuit of that cap, by setting $Y_{j,c_j}=1$ and $Y_{j,1-c_j}=0$ for its encoding $c$.
The subcircuit below a gate of a circuit of size at most $n^k$ is again such a circuit.
So the truth table polynomial of every gate has a rational circuit of resource at most $2^{\eta n}$.
Clear its rational denominators by \cref{src:5.14}, then apply the typed component extraction of \cref{src:5.13} to the numerator.
The numerator already computes the desired full-type polynomial, scaled by the denominator, but its syntax need not be typed.
The extraction costs $3^d$ times a polynomial in its prior resource and preserves the degree bound.
Thus each honest gate certificate has
\[
\log_2R\le a'\eta n+(\log_23)\,n/b+O_{k,b}(\log n)
\]
for an absolute constant $a'$.

Step 6: the choice of constants.
Choose $\varepsilon=1/4$, then a fixed $b$ so that $C_{1/4}\log_2(3)/b<1/8$, then a sufficiently small $\eta$ with $C_{1/4}\,a'\eta<1/8$.
The choices can be made in this order because $C_{1/4}$ does not depend on $b$, by Step 2.
The algorithm guesses every gate certificate with the resulting resource bound and runs the sound verifier of Step 1.
Honest descriptions exist on every unsatisfiable input, by Step 5.
By Step 2, the tests take time at most
\[
2^{n/4}(R+n+s)^{C_{1/4}}\le 2^{n/4+n/8+n/8+O(\log n)},
\]
and the guesses are shorter.
So all tests and guesses take at most $2^{3n/4}$ time eventually, for every fixed polynomial Boolean size exponent $k$.
The first alternative now follows from the theorem of Williams, \cref{src:19.1}(i).
\end{proof}

\begin{remark}\label{src:19.1:rem1}
The assertion of \cref{src:19.2} is relative to the integer contraction theorem with a fixed exponent, \cref{src:5.17}.
It is not a new application of full efficient polynomial identity testing in the sense of Kabanets and Impagliazzo \cite{KI04}.
It charges both the rational encoding and the complete formal degree.
Allowing unrestricted complex constants, or replacing this resource by size alone, is not justified.
The near-maximal result of Chukhin, Gajulapalli, Golovnev and Mihajlin \cite{CGGM26}, an alternative between a Boolean branch and a branch for constant-free integer computation, is separate and earlier work.
Their Boolean branch and the resource charged here are different.
\end{remark}

\subsection{Verification of a product by two annihilations}\label{sec:src:19.2}

We now turn to the framework of \cite{CGGM26} over finite fields.
Over a finite field a sum of squares can vanish although its terms do not.
So the positive test of \cref{src:5.18} is not available, and the gate equations must be verified as identities.
The equations at inputs and at NOT gates are linear in the tables.
The equation at an AND gate is not: the table $A$ of the gate must be the entrywise product of the tables $B$ and $C$ of its two inputs.
One way to check it would be to compute a description of the product from the descriptions of $B$ and $C$ and to compare the result with $A$.
That needs a compiler for nonlinear outputs in the language of descriptions, and such a compiler may be costly or may not exist.
The check can instead be separated into linear relations and annihilations, where an annihilation is the statement that the entrywise product of two supplied tables is zero.

We describe the separation in general.
On a finite label set let $J$ be the all-one table and let $\circ$ denote the entrywise product.
The entries lie in any unital commutative ring.
Suppose that the table $C$ takes its entries in a finite list of scalars $c_i$.
To verify $A=B\circ C$, exhibit tables $W_i$ such that
\[
\sum_iW_i=B,\qquad \sum_ic_iW_i=A,\qquad (C-c_iJ)\circ W_i=0\ \text{ for every } i .
\]
The conditions imply the desired equality by distributing $C$.
The third condition says that $C\circ W_i=c_iW_i$, so
\[
B\circ C=\sum_iC\circ W_i=\sum_ic_iW_i=A .
\]
This derivation does not use the promise that the entries of $C$ lie in the list, which we call the spectral promise.
So the conditions imply $A=B\circ C$ even when the spectral promise fails.
Over a field with distinct $c_i$, and when the promise holds, the honest $W_i$ are unique.
The third condition forces $W_i$ to vanish at every label where $C$ differs from $c_i$, and the first condition then makes $W_i$ the restriction of $B$ to the set of labels where $C$ takes the value $c_i$.
We charge the number of spectral values.
We do not assert a cheap compiler for these restrictions in a general grammar, that is, in a general language of descriptions.

For a Boolean table $C$ the list is $\{0,1\}$.
The table for the value $1$ is then $A$ itself, the table for the value $0$ is $B-A$, and the two linear conditions hold by construction.
What remains are two annihilations.
No mask has to be supplied, that is, no separate description of a restriction of $B$.

\begin{lemma}\label{src:19.3}
For arbitrary tables $A$, $B$, $C$ in a commutative ring, the identities
\[
A\circ(J-C)=0,\qquad (B-A)\circ C=0
\]
imply $A=B\circ C$.
If $C\circ C=C$, they are also necessary.
In particular they are sound even on arbitrary malicious guesses of gate tables, and complete on correct Boolean products.
\end{lemma}

\begin{proof}
The first identity says $A-A\circ C=0$, so it implies $A=A\circ C$.
The second implies $B\circ C=A\circ C$.
Together they give $A=B\circ C$.
Conversely, substituting $A=B\circ C$ gives
\begin{align*}
A\circ(J-C)&=B\circ C-B\circ C\circ C=B\circ(C-C\circ C),\\
(B-A)\circ C&=B\circ C-B\circ C\circ C=B\circ(C-C\circ C).
\end{align*}
So both residuals equal $B\circ(C-C\circ C)$, which vanishes by idempotence.
\end{proof}

This reduction matters because computing a product of two arbitrary succinct coefficient tables may be far harder than verifying an output that has already been supplied.
Only proofs of zero products and closure under affine combinations are used here.
In particular, if the output $A$ of the AND gate is already available, the auxiliary table $B-A$ is obtained by subtraction and not by a new nonlinear synthesis.
\Cref{sec:src:7,sec:src:8,sec:src:9,sec:src:10,sec:src:11,sec:src:12} give several proof mechanisms for such annihilations.
Each mechanism has its own completeness hypothesis.

\subsection{The resource inequality over a fixed finite field}\label{sec:src:19.3}

We now state what a verifier built on \cref{src:19.3} gives over a fixed finite field $\F$.
Two facts are imported from \cite{CGGM26}.
They play the roles that the permanent and the theorem of Williams played in \cref{sec:src:19.1}.
In place of the permanent there is a universal family $U_N$ in $\VNP$ over $\F$, which depends on the characteristic.
In place of the theorem of Williams there is a theorem that admits circuits of exponential size $2^{\rho n}$ and yields a near-maximal circuit lower bound for $\NE$.

We use the following terms.
For a Boolean circuit whose $n$ inputs are divided into $d$ blocks, the assignment polynomial of degree $d$ is the set-multilinear polynomial whose coefficient table is the truth table of the circuit, as in the proof of \cref{src:19.2}.
Its number of variables, one for each block and each value of that block, is denoted by $t$ and is called the grouped native variable count.
An ordinary circuit is an arithmetic circuit over $\F$ with no restriction on its form, and $\operatorname{asize}_{\F}$ is the size of a smallest such circuit.
An eventual bound is a bound that holds for all sufficiently large $N$.

\begin{theorem}[{\cite[Lemma 6.2 and Theorem 7.1]{CGGM26}}]\label{src:19.4}
Fix a finite field $\F$.
The universal family $U_N$ of \cite{CGGM26}, which depends on the characteristic, is a fixed $\VNP$ family.
\begin{enumerate}[label=(\roman*)]
\item Under the eventual bound $\operatorname{asize}_{\F}(U_N)\le N^\kappa$, $\kappa\ge 1$, their Lemma 6.2 supplies ordinary circuits of size $(t+M)^\kappa\log^{O(1)}(t+M)$ for the assignment polynomial of degree $d$ of every Boolean circuit of size $M$, where $t$ is its grouped native variable count.
\item Their Theorem 7.1 says that under the same eventual bound, if Boolean Circuit-UNSAT at size cap $2^{\rho n}$ is in nondeterministic time $O(2^{(1-\rho)n})$ for a fixed $0<\rho<1/2$, then $\NE\not\subseteq\SIZE[2^n/(2n)]$.
\end{enumerate}
\end{theorem}

We call the conclusion $\NE\not\subseteq\SIZE[2^n/(2n)]$ of part (ii) the Boolean alternative.

The next theorem is a transfer statement with explicit exponents.
It has two hypotheses of different kinds, and the two must be kept apart.

The first hypothesis is algorithmic.
We are given a language in which tables are described.
We call it a supplied-table grammar, because the tables are supplied to the verifier by a prover and are not computed by the verifier.
A description in the grammar has a resource $R$, which measures its size.
The grammar comes with sound proof verifiers for three kinds of statements about described tables: checks of syntax and of input tables, linear identities between a bounded number of tables, and annihilations of two factors.
The indices $0$, $L$ and $Z$ refer to these three kinds.
A verifier receives descriptions and a proof string, and it is sound if it accepts no false statement, whatever it is given.

The second hypothesis concerns existence.
It says that the truth tables in question have descriptions that are not much larger than their ordinary arithmetic circuits, and that the true relations between these honest descriptions have proofs that the verifiers accept.
The first hypothesis does not imply the second.

\begin{theorem}\label{src:19.5}
Fix $d$ and $\F$, and suppose the following.
\begin{enumerate}[label=(\alph*)]
\item A supplied-table grammar has sound proof verifiers for checks of syntax and inputs, for linear identities of bounded arity, and for annihilations of two factors, of cost $R^{a_i}t^{b_i}\poly_d(\log t)$ for $i\in\{0,L,Z\}$, including all proof bits and actual table resources $R$, with $a_i\ge 1$, $b_i\ge 0$.
\item Separately, every Boolean assignment polynomial with ordinary arithmetic circuit size $s$ has a valid description of resource
\[
R\le C_d\,s^{\sigma_d}t^{\tau_d}\log^{O_d(1)}(s+t),\qquad \sigma_d>0,\ \tau_d\ge 0,
\]
and true needed relations on the honest descriptions have accepting proofs within the bounds.
\end{enumerate}
Then either the Boolean alternative in \cref{src:19.4} holds, or the same $U_N$ exceeds $N^\kappa$ in arithmetic size infinitely often, for each
\[
1<\kappa<\min_i\frac{d-b_i-a_i\tau_d}{a_i\sigma_d}.
\]
If the endpoints are unbounded along fixed degrees with these hypotheses, the arithmetic alternative is $\VP_{\F}\ne\VNP_{\F}$.
\end{theorem}

The logical form is the following.
Hypotheses (a) and (b) are assumed; neither is proved in this paper.
Under them, and for each $\kappa$ in the stated range, at least one of two statements holds: the Boolean lower bound $\NE\not\subseteq\SIZE[2^n/(2n)]$, or the arithmetic lower bound $\operatorname{asize}_{\F}(U_N)>N^\kappa$ for infinitely many $N$.
The theorem does not say which.
The endpoint in the last sentence is the upper end $\min_i(d-b_i-a_i\tau_d)/(a_i\sigma_d)$ of the range of $\kappa$.
If the hypotheses hold for a sequence of fixed degrees $d$ along which this endpoint is unbounded, the arithmetic statement holds for every $\kappa$ unless the Boolean alternative holds.

The proof is the scheme of \cref{src:19.2} with the roles filled as described.
Under an eventual bound $N^\kappa$ on $U_N$, every gate table of a circuit has a small ordinary circuit and hence, by (b), a small description.
The algorithm guesses the descriptions and verifies the gate equations with the verifiers of (a).
The range of $\kappa$ is the range in which this algorithm is fast enough for \cref{src:19.4}(ii).

\begin{proof}
Fix $\kappa$ in the stated range and assume, in place of the arithmetic alternative, the eventual small bound $\operatorname{asize}_{\F}(U_N)\le N^\kappa$.
We show that the Boolean alternative holds.

Parameters.
Put
\[
\Theta=\max_i\bigl(a_i(\sigma_d\kappa+\tau_d)+b_i\bigr).
\]
The upper bound on $\kappa$ says that $\Theta<d$.
Divide the $n$ Boolean bits into $d$ consecutive blocks, so that $t=\Theta_d(2^{n/d})$.
Choose $\rho>0$ sufficiently small that $\rho<1/d$, $\rho<1/2$ and $2\rho+\Theta/d<1$.

Honest descriptions.
Consider a Boolean circuit of size $M\le 2^{\rho n}$.
Each gate function, and any honest auxiliary function such as a complement, is computed by a Boolean circuit of size $O(M)$.
Since $\rho<1/d$ we have $M=O(t)$.
So \cref{src:19.4}(i) gives ordinary circuits of size $t^{\kappa+o(1)}$ for the assignment polynomials of these functions.
The extra realization assumption (b) then gives descriptions with resource $t^{\sigma_d\kappa+\tau_d+o(1)}$.

The algorithm.
Guess the descriptions and the proof strings for the gate tables.
Check inputs and constants against literal selector tables.
Check a NOT gate by a linear equality.
Check an AND gate by \cref{src:19.3}, together with its necessary affine auxiliaries: if $A$ is the table of the gate and $B$, $C$ are the tables of its inputs, the tables $J-C$ and $B-A$ are tied to $A$, $B$, $C$ by linear identities, and the two annihilations of the lemma are verified.
Finally check that the output table is zero.

Soundness.
By \cref{src:19.3} and topological induction, if all checks pass then every guessed table is the truth table of its gate, and the zero output shows that the circuit is unsatisfiable.
No assertion that a guessed function is Boolean is trusted, since the lemma holds for arbitrary tables.

Completeness.
For an unsatisfiable circuit, hypothesis (b) provides simultaneous honest representations and accepting proofs of their relations.
The algorithm guesses them.
It does not need to construct them deterministically.

Time.
There are $O(M+n)$ descriptions and obligations.
By (a), each costs at most $R^{a_i}t^{b_i}\poly_d(\log t)\le t^{\Theta+o(1)}=2^{(\Theta/d)n+o(n)}$.
So the total time including guesses is
\[
2^{(\rho+\Theta/d)n+o(n)}\le O\bigl(2^{(1-\rho)n}\bigr),
\]
where the inequality is the condition $2\rho+\Theta/d<1$.

Conclusion.
Under the eventual bound, Boolean Circuit-UNSAT at size cap $2^{\rho n}$ is in nondeterministic time $O(2^{(1-\rho)n})$ with $0<\rho<1/2$.
The imported theorem, \cref{src:19.4}(ii), gives the Boolean alternative.
Contraposing, if the Boolean alternative fails, then the eventual bound fails, so $U_N$ exceeds $N^\kappa$ in arithmetic size infinitely often.

Unbounded endpoints.
Suppose the allowed endpoint grows without bound along fixed degrees, and the Boolean alternative fails.
Then every proposed fixed polynomial upper bound on this same $\VNP$ family contradicts the theorem at one fixed sufficiently large degree.
So $U_N$ has no arithmetic circuits of polynomial size over $\F$, and since it is a $\VNP$ family, $\VP_{\F}\ne\VNP_{\F}$.
\end{proof}

If $\VP_{\F}\neq\VNP_{\F}$, as announced in \cite{ClaudeVP26,OpenAIVP26}, and if the family $U_N$ is complete for $\VNP_{\F}$, then $U_N$ exceeds every fixed power of $N$ in arithmetic size infinitely often.
The arithmetic alternative of \cref{src:19.5} then holds for every $\kappa$, whatever the verifiers of hypothesis (a) cost, and the theorem gives no information on the Boolean alternative.
We keep the statement because its hypotheses, and the exponents that they would have to meet, describe what an identity test over a fixed finite field has to achieve.

\begin{remark}\label{src:19.3:rem1}
The second hypothesis of \cref{src:19.5} is essential, even for nondeterministic verification.
A weaker hypothesis is sufficient: the existence of one simultaneous collection of economical honest gate descriptions with accepting proofs of all their relations.
Separate choices and separate existence claims need not cohere.
A description that exists for each gate on its own and a proof that exists for each relation on its own need not fit together.

There is a variant with a packed trace.
In it the native groups contain labels that select a gate or a suffix, as well as input bits.
With $D$ groups, putting all selector bits in one group gives a near-optimal alphabet scale
\[
T=\Theta_D\max\bigl(M,(2^nM)^{1/D}\bigr).
\]
Under the same assumption on $U_N$, a trace of all values has an ordinary circuit of size $(T+M+n)^\kappa\polylog(T+M+n)$.
Its honest annotated representation may still be dense.

The exact packing is given in \cref{app:PL:packing}, the conversion to formulas when verification is available only for branching programs in \cref{app:PL:formulas}, and the accounts of the mixed exponents in \cref{app:PL:mixed}.
For example, one endpoint, in characteristic two, uses $D=72$, $\kappa=2$, and a cap on helper tables that are auxiliary, of degree four, of slot support one, and aggregate; these terms are defined in \cref{app:PL:mixed}.
Its checker exponent is $60$, and its exponent for the input cap of branching programs is $1/64$.

The statement that results is a trichotomy.
It retains a third possibility: that a sequence of unsatisfiable branching programs lacks any economical honest proof in that particular certificate language.
This branch has not been eliminated.
The conditional statement with three branches is not an unrestricted separation of $\VP$ and $\VNP$ over a finite field.
\end{remark}

\subsection{A flattening barrier for functions with small branching programs}\label{sec:src:19.4}

The missing premise about representations, hypothesis (b) of \cref{src:19.5}, is a mathematical problem and not only a technical requirement.
The schemes considered in \cref{src:19.7}, which reconstruct a table explicitly from dense local factors attached to blocks of input bits, are cheap only if the table has small rank across the cuts between the blocks.
One may hope that tables which come from small Boolean devices always admit a good grouping of the input bits, perhaps after a linear change of the bits.
The construction below limits this hope.
It has ordinary Boolean descriptions of polynomial size, and its truth table has almost full flattening rank after every affine change of all input bits.
Hence searching for a different affine grouping cannot save some explicit reconstruction schemes, and \cref{src:19.7} says which ones.

We fix the notation.
Let $g$ be a function of $N$ bits with values $0$ and $1$, and let $S$ be a set of coordinates, which we call a coordinate cut.
The flattening $\operatorname{Flat}_S(g)$ is the matrix with $2^{\abs{S}}$ rows and $2^{N-\abs{S}}$ columns, whose rows are indexed by the values of the bits in $S$ and whose columns are indexed by the values of the other bits, and whose entries are the values of $g$.
The entries $0$ and $1$ can be read in any field $\mathbb{K}$, and $\rank_{\mathbb{K}}$ is the rank over that field.
We call $\mathbb{K}$ the arithmetic field, to distinguish it from the field $\F_2$ of the input bits.
An invertible affine input map is a map $\phi(x)=Vx+c$ of $\F_2^N$ with $V$ invertible, and $\mathbf{1}[\,\cdot\,]$ denotes the indicator of a condition.
The rank of a flattening is at most $2^{\min(\abs{S},N-\abs{S})}$.
The theorem reaches this bound up to a loss of $\Delta=O(\log n)$ in the exponent.

\begin{theorem}\label{src:19.6}
For even $n\ge 8$, put $\ell=\ceil{\log_2(n^2)}$, $B=2^\ell$, $N=n+\ell$ and $\Delta=2\ell+6$.
There are binary matrices $H_z$ of full row rank and of size $(n/2)\times n$, indexed by $z\in\F_2^\ell$, with total description $O(n^4)$, such that $f(a,z)=\mathbf{1}[H_za=0]$ satisfies
\[
\rank_{\mathbb{K}}\operatorname{Flat}_S(f\circ\phi)\ge 2^{\max(0,\,\min(\abs{S},N-\abs{S})-\Delta)}
\]
for every invertible affine input map $\phi$, every coordinate cut $S$ and every arithmetic field $\mathbb{K}$.
The function has a deterministic branching program of polynomial size, which may read a bit many times, with this list of matrices as advice.
The list can be found deterministically in $2^{O(n^4)}$ time and polynomial space; no uniform construction in polynomial time is asserted.
\end{theorem}

The matrices are chosen at random.
The proof combines four facts.
The first is a rank formula for matrices that compare the images of two subspaces under a binary linear map; it holds over every field.
The second is a tail bound for the rank of a random binary matrix.
The third finds, inside the flattening of $f\circ\phi$ for any $\phi$ and $S$, a submatrix of the kind in the first fact for each selector $z$.
The fourth is a union bound over all pairs $(\phi,S)$.
It is affordable because there are $B\ge n^2$ independent selectors and only one of them needs to succeed for a given pair.

\begin{proof}
Step 1: a rank formula.
Let $H$ be a binary linear map and let $U$, $W$ be binary subspaces that are disjoint, meaning that they meet only in zero.
Consider the matrix with rows indexed by $u\in U$, columns indexed by $w\in W$, and entries $\mathbf{1}[H(u+w)=0]$.
We claim that it has rank $2^{\dim(H(U)\cap H(W))}$ over every arithmetic field.
The entry at $(u,w)$ is one if and only if $Hu=Hw$.
Group the rows by their syndromes $Hu$ and the columns by their syndromes $Hw$.
The nonzero entries then form disjoint all-one rectangles, one for every common syndrome in $H(U)\cap H(W)$, and no two rectangles share a row or a column.
Their ranks add, regardless of the arithmetic characteristic, so the rank is the number of common syndromes.

Step 2: rank deficiency of a random matrix.
For a uniform binary $r\times s$ matrix, the probability that its rank is at most $\min(r,s)-j$ is at most
\[
4\cdot 2^{-j(\abs{r-s}+j)} .
\]
When $s\le r$, the rank is at most $s-j$ if and only if the kernel contains a subspace of dimension $j$.
We take a union bound over these kernel subspaces.
Their number is at most $4\cdot 2^{j(s-j)}$, and each is killed by the matrix with probability $2^{-rj}$, since each of the $r$ rows must vanish on $j$ independent vectors.
The other case follows by transposing.

Step 3: a submatrix of the flattening.
Fix $\phi(x)=Vx+c$ and a cut $S$.
Let $E_S$ and $E_{\bar S}$ be the coordinate subspaces of $\F_2^N$ spanned by the unit vectors in $S$ and outside $S$, of dimensions $a\le b$.
We may assume $a\le b$ because transposing a matrix does not change its rank.
In the rest of the proof $a$ and $b$ denote these dimensions and no longer the argument of $f$.
The argument of $f$ has $n$ data coordinates and $\ell$ selector coordinates, and we call them the old coordinates.

In each side of the cut take the kernel of the old selector projection of $V$.
That is, let $K_S$ be the set of $x\in E_S$ such that the old selector coordinates of $Vx$ vanish, and define $K_{\bar S}\subseteq E_{\bar S}$ in the same way.
The projection has rank at most $\ell$, so $\dim K_S\ge a-\ell$ and $\dim K_{\bar S}\ge b-\ell$.
Then project the images $VK_S$ and $VK_{\bar S}$ onto the old $n$ data coordinates, and call the results $U$ and $W$.
A vector $Vx$ with $x$ in one of the kernels has zero old selector coordinates, so it is determined by its data part, and $V$ is injective.
Hence $K_S\to U$ and $K_{\bar S}\to W$ are bijections, which gives
\[
\dim U\ge a-\ell,\qquad \dim W\ge b-\ell .
\]
The spaces $U$ and $W$ are disjoint, by the injectivity of $V$ and the zero old selector coordinates: a common element comes from $x\in K_S$ and $y\in K_{\bar S}$ with $Vx=Vy$, so $x=y$ lies in $E_S\cap E_{\bar S}=0$.

For each old selector $z$, center at the point $x_0=V^{-1}((0,z)-c)$, for which $\phi(x_0)=(0,z)$.
Vary the two cut sides independently in the two kernels.
For $x_S\in K_S$ and $x_{\bar S}\in K_{\bar S}$ we get
\[
\phi(x_0+x_S+x_{\bar S})=(u+w,\,z),
\]
where $u\in U$ and $w\in W$ are the data parts of $Vx_S$ and $Vx_{\bar S}$.
Different $x_S$ give different rows of $\operatorname{Flat}_S(f\circ\phi)$, and different $x_{\bar S}$ give different columns.
So the points $x_0+x_S+x_{\bar S}$ fill out the submatrix of the flattening on these rows and columns, and its entries are $\mathbf{1}[H_z(u+w)=0]$.
This submatrix is the matrix of Step 1 for $H_z$, $U$, $W$, which compares syndromes.
Consequently, for every $z$ and every field $\mathbb{K}$,
\begin{equation}\label{eq:S21:flat-sub}
\rank_{\mathbb{K}}\operatorname{Flat}_S(f\circ\phi)\ge 2^{\dim(H_z(U)\cap H_z(W))}.
\end{equation}

Step 4: one list for all maps and cuts.
Choose the matrices $H_z$ independently and uniformly among the binary matrices of full rank with $r=n/2$ rows and $n$ columns.
Fix a pair $(\phi,S)$, and with it $U$ and $W$.
For a uniform binary $r\times n$ matrix, the restriction to $U$ is, in a basis of $U$, a uniform $r\times\dim U$ matrix.
By Step 2 with $j=4$, the rank of this restriction is less than $\min(r,\dim U)-3$ with probability at most $4\cdot 2^{-16}$, and the same holds for $W$.
Conditioning on full rank multiplies probabilities by less than $4/3$, because a uniform $r\times n$ matrix has full row rank with probability at least $1-2^{r-n}\ge 15/16$.
So for each $z$, with failure probability at most $1/32$, both restriction ranks $\dim H_z(U)$ and $\dim H_z(W)$ are at least $\min(r,\dim U)-3$ and $\min(r,\dim W)-3$.
In that case we call the selector $z$ successful for the pair.
The matrices are independent, so the probability that all $B$ selectors fail is at most $2^{-5B}$.
There are fewer than $2^{N^2+2N}$ pairs of an affine map and a cut, since there are fewer than $2^{N^2}$ invertible matrices $V$, and $2^N$ vectors $c$ and $2^N$ cuts.
Since $B\ge n^2$ and $N\le 2n$, we have $N^2+2N\le 4n^2+4n\le 5n^2\le 5B$.
So a union bound over all pairs gives a failure probability less than one.
Hence one list works for all maps and cuts: for every pair some selector is successful.
There is no union over arithmetic fields, because the argument with syndrome rectangles in Step 1 handles every field simultaneously.

Step 5: the exponent.
Fix a pair $(\phi,S)$ and a successful selector $z$.
Both $H_z(U)$ and $H_z(W)$ are subspaces of $\F_2^r$, so the exponent in \eqref{eq:S21:flat-sub} is at least
\[
\dim H_z(U)+\dim H_z(W)-r\ge\min(r,\dim U)+\min(r,\dim W)-r-6 .
\]
Recall that $a+b=N=n+\ell$ and $n=2r$.
If $a\le r$, use $\dim U\ge a-\ell$ and $\dim W\ge b-\ell=n-a\ge r$.
The two minima are at least $a-\ell$ and $r$, and the exponent is at least $a-\ell-6\ge a-2\ell-6$.
Otherwise $r<a\le N/2=r+\ell/2$.
The lower bound $\dim U\ge a-\ell$ gives $\min(r,\dim U)\ge a-\ell$, since $a-\ell\le r$.
The lower bound $\dim W\ge b-\ell=n-a$ gives $\min(r,\dim W)\ge n-a$, since $n-a<r$.
So the two lower bounds give an exponent of at least
\[
(a-\ell)+(n-a)-r-6=r-\ell-6\ge a-2\ell-6 ,
\]
where the last step uses $a\le r+\ell$.
In both cases the exponent is at least $a-\Delta$, and $a=\min(\abs{S},N-\abs{S})$.
A zero pair also supplies rank at least one: the entry at $u=0$, $w=0$ is one, so the matrix is not zero.
This proves the stated flattening bound on the full matrix.

Step 6: description, search, and the branching program.
We have $B<2n^2$, so the list has $Brn=O(n^4)$ bits.
All lists can be enumerated, and each can be checked against all maps and cuts for the property of Step 4, within $2^{O(n^4)}$ time and polynomial space.
A list with that property satisfies the rank bound by Steps 1, 3 and 5.
A branching program for $f$ reads the selector, then computes each of the $r$ binary parities given by the rows of its selected matrix and rejects at a failed equation.
Its size is $O(Bn^2)$, as required.
\end{proof}

The corollary turns the rank bound into a cost bound for one family of schemes.
We describe the family only as far as the bound requires.
After an affine change of the input, the $N$ bits are divided into $m$ blocks, and the $j$-th block has $b_j$ bits.
Fixing the bits outside the $j$-th block gives a vector of length $2^{b_j}$, which we call a fiber of the table along the block.
The fibers along the block span a space whose dimension $\rho_j$ is the rank of the flattening across the cut between the block and the others.
The schemes in question attach to each block a set of samples and an explicit dense matrix, with one row for each of the $2^{b_j}$ values of the block, whose purpose is to span or to reconstruct these fibers from the samples.
They also visit the full Cartesian product of the sample sets of the blocks.

\begin{corollary}\label{src:19.7}
For the preceding table after any affine input change, partition its $N$ bits into any $m$ blocks of sizes $b_j$, with ranks $\rho_j$ across the block cuts.
An architecture which materializes explicit dense local factor or reconstruction matrices spanning these actual fibers and visits the full Cartesian product of local sample sets must pay at least
\[
\max\Bigl\{\max_j 2^{b_j}\rho_j,\ \prod_j\rho_j\Bigr\}\ge 2^{N-m\Delta}.
\]
In particular for fixed $m$ the cost is $2^N/N^{O_m(1)}$, even with unequal alphabets and budgets.
\end{corollary}

\begin{proof}
Sampling followed by reconstruction must be injective on the span of the fibers along a block, hence each sample set has size at least $\rho_j$.
Its dense local matrix has $2^{b_j}$ rows and at least $\rho_j$ columns, so it has at least $2^{b_j}\rho_j$ entries.
The Cartesian product of the sample sets has at least $\prod_j\rho_j$ elements.
So the cost is at least the maximum on the left.

For the inequality, suppose that all blocks have $b_j\le N/2$.
Then \cref{src:19.6} gives $\rho_j\ge 2^{b_j-\Delta}$ for every block.
Multiplying these flattening lower bounds, we get
\[
\prod_j\rho_j\ge 2^{\sum_j(b_j-\Delta)}=2^{N-m\Delta}.
\]
If some block exceeds $N/2$, the theorem gives $\rho_j\ge 2^{N-b_j-\Delta}$ for it, and its dense matrix alone requires at least
\[
2^{b_j+N-b_j-\Delta}=2^{N-\Delta}\ge 2^{N-m\Delta}
\]
entries.
For fixed $m$ we have $2^{m\Delta}=2^{6m}B^{2m}\le 2^{6m}(2n^2)^{2m}=N^{O_m(1)}$, which gives the last statement.
\end{proof}

\begin{remark}\label{src:19.4:rem1}
This example can occur at a reachable suffix of a small unsatisfiable branching program.
Let the program first test the complement of the membership predicate $H_za=0$, rejecting the members, and follow this by another test of membership.
The whole accept condition is then impossible, so the program is unsatisfiable, but the distinguished suffix computes the hard table.

The cost bound of \cref{src:19.7} is nevertheless about explicit reconstruction of that table.
It is not about every proof that a residual is zero.
A zero residual itself has rank zero, and cancellation, implicit arrays, multiple layouts, or a more general nonlinear coordinate change may avoid the bound.
Indeed, the transformation to systematic coordinates of $H_z$ trivializes this particular membership function.
This is a change of the data coordinates that depends on the selector $z$, after which the condition $H_za=0$ says that $n/2$ of the new coordinates vanish.
A change of coordinates that varies with the selector is in general not an affine map of all input bits, and the theorem says nothing about it.
The construction rules out one substantial and well-defined strategy, and at the same time it shows which freedom a successful strategy must exploit.
\end{remark}

\section{Hardness of rank-two completion and circuits on a prescribed split}
\label{sec:src:20}

The lower-bound arguments for witnesses in the preceding sections use exact verification over the integers, or over the rationals with a bound on heights.
They do not rest on the premise of an identity test over one fixed finite field that works on all instances.
We return to that premise in \cref{sec:src:21.10}.

This section adds two results of a different kind.
Both bear directly on the algorithms of this paper that work with coefficient arrays, here in the Boolean setting of \cref{sec:src:6}.
Their hypotheses differ from those of the integer and arithmetic results.

The first result is a limit.
The algorithms of \cref{sec:src:6} complete a partially specified Boolean matrix at rank one, by \cref{src:6.5}, and at higher rank when every unknown factor has at most one free bit, by \cref{src:6.6}.
We show that with two free bits for each factor the problem is $\NEXP$-complete, already at rank two, when the instance is given by small circuits (\cref{src:20.1:thm1}).
An elementary example then shows that the vanishing of the observed minors does not detect an inconsistency that sits on a cycle of observed blocks (\cref{src:20.1:ex1}).

The second result turns the counting theorem of \cref{sec:src:6} into a lower bound, for a class of Boolean circuits tied to one prescribed split of the inputs.
We describe the class in \cref{sec:src:20.2}.
The lower bound and its proof are the subject of \cref{sec:src:21}.

\subsection{Succinct rank-two completion}
\label{sec:src:20.1}\label{sec:src:20.1.1}

We recall the repair problem of \cref{sec:src:6.4}.
The rows and the columns of a Boolean matrix are indexed by binary labels $a$ and $b$.
A set $E$ of pairs $(a,b)$, the observed region, is the common zero set of residuals $g_j(a,b)=u_j(a)^{T}v_j(b)$ over $\F_2$.
Here the vector $u_j(a)$ is computed from the row label alone and $v_j(b)$ from the column label alone.
We call such an expression separated, and the common length of $u_j$ and $v_j$ its width.
A residual is thus a parity of products of one row bit and one column bit.
On $E$ the matrix must take the values of a candidate $F(a,b)=p(a)^{T}q(b)$, which is given in the same separated form.
Outside $E$ nothing is required.
To repair the matrix at rank $r$ is to find a matrix of rank at most $r$ over $\F_2$ that agrees with $F$ on $E$, or to show that there is none.
We call such a matrix a completion, and the pairs in $E$ the observed entries.

Rank one is settled by \cref{src:6.5}.
Beyond rank one, a completion $M(a,b)=u_a^{T}v_b$ with factors $u_a,v_b\in\F_2^{r}$ determines its factors only up to a change of basis of $\F_2^{r}$.
The algorithm described before \cref{src:6.6} removes this freedom with an anchor, which is an observed invertible $r\times r$ minor: the column factors of the anchor are made the standard basis and its row factors the rows of the minor.
Sweeps of linear algebra then confine each remaining factor to an affine subspace of $\F_2^{r}$, its domain.
A factor whose domain has affine dimension $t$ has $t$ free bits.
\Cref{src:6.6} finds a completion, or rejects soundly, when every domain has affine dimension at most one.
In that case the conditions between the free bits form a 2-CNF.

We now show that efficient completion stops there.
At rank two a domain has affine dimension at most two, so two free bits for each factor is the general case.
A hardness example in which the graph is listed explicitly could be dismissed, because a dense adjacency matrix in the input is already as large as the matrix to be completed.
The instances below do not have that defect.
They are given by small circuits, in the succinct format that the algorithms of \cref{sec:src:6} accept, and they contain an anchor.

\begin{definition}\label{src:20.1:def1}
An instance of the succinct rank-two repair problem is given by a label length $m$ and by Boolean circuits.
The rows and the columns are both indexed by the binary labels of length $m$.
There are $P=Q=2^{m}$ rows and columns, and the domain has $n=2m$ label bits.
The circuits evaluate the separated factors $u_j(a)$ and $v_j(b)$ of residuals $g_1,\dots,g_h$, which define the observed region
\[
E=\bigl\{(a,b) : g_j(a,b)=u_j(a)^{T}v_j(b)=0 \text{ in } \F_2 \text{ for } j=1,\dots,h\bigr\},
\]
and the separated factors $p(a)$ and $q(b)$ of a Boolean candidate $F(a,b)=p(a)^{T}q(b)$.
Each circuit reads one label only.
The instance also supplies an anchor: two row labels and two column labels whose four pairs lie in $E$, and on which the values of $F$ form an invertible $2\times 2$ matrix over $\F_2$.
We write $S$ for the total size of the circuits.
The intended regime is that the circuits have polynomial size and that there are polynomially many residuals.

The question is whether some matrix of rank at most two over $\F_2$ agrees with $F$ on $E$.
Each factor outside the anchor is allowed two free bits: when the matrix is written as $M(a,b)=u_a^{T}v_b$ with $u_a,v_b\in\F_2^{2}$, no restriction is placed on the vectors $u_a$ and $v_b$.
\end{definition}

The next theorem says that this problem is as hard as any problem that can be solved in nondeterministic exponential time.
The rows and columns that do not belong to the anchor are called ordinary.

\begin{theorem}\label{src:20.1:thm1}
The succinct rank-two repair problem is $\NEXP$-complete under ordinary polynomial-time reductions.
This holds even for instances in which every ordinary row and every ordinary column has at most six observed entries.
\end{theorem}

The hardness invokes only the classical $\NEXP$-completeness of succinct graph 3-colourability \cite{PY86}.
That problem is also stated, with its input given as an adjacency circuit, in Chen et al., 2022, \S III.A.
The reductions to our format are elementary.

\begin{proof}
A matrix of rank at most two over $\F_2$ has the form $M(a,b)=u_a^{T}v_b$ with factors in $\F_2^{2}$, and $\F_2^{2}$ has three nonzero vectors.
These serve as the three colours.
A zero on the diagonal ties the column factor of a vertex to its row factor, and a one at an edge says that the row factors of the two endpoints differ.
For the instance to be succinct, two things must be arranged.
Firstly, a small circuit must list the observed entries of a row from the label of that row alone; Step~1 replaces the graph by a graph of bounded degree whose lists of neighbours are computed in this way.
Secondly, the observed region and the prescribed values must be separated parities; Step~2 obtains them by interpolation over a field of characteristic two.
Step~3 shows that completions correspond to colourings, and membership in $\NEXP$ is by guessing the factors.

\smallskip\noindent
Step 1: a graph of bounded degree with lists of neighbours computed by a circuit.
Let an undirected simple graph $G$ on $N=2^{\ell}$ vertices be given by an adjacency circuit, which reads two vertices $u,v\in[0,N)$ in binary and says whether $uv$ is an edge.
We build a new graph $G'$.
Replace each vertex $u$ by copies $c_{u,v}$, one for every index $v\in[0,N)$.
We force the copies of $u$ to have equal colours as follows.
For each pair of cyclically consecutive indices $v,v+1$, add two vertices $p_{u,v}$ and $q_{u,v}$, joined to each other and both joined to $c_{u,v}$ and to $c_{u,v+1}$.
In a proper colouring with three colours, $p_{u,v}$ and $q_{u,v}$ have distinct colours, and this forces both endpoints $c_{u,v}$ and $c_{u,v+1}$ to have the remaining colour.
Conversely, any common colour of the two endpoints extends to the gadget: $p_{u,v}$ and $q_{u,v}$ receive the other two colours.
Finally, connect $c_{u,v}$ with $c_{v,u}$ when the original edge $uv$ exists, and only then.

The new graph is 3-colourable if and only if the old one is.
Indeed, in a proper 3-colouring of $G'$ all copies of $u$ have one colour $\chi(u)$, by the gadgets along the cycle of indices.
If $uv$ is an edge of $G$, the copies $c_{u,v}$ and $c_{v,u}$ are adjacent, so $\chi(u)\neq\chi(v)$.
In the other direction, a proper 3-colouring $\chi$ of $G$ colours every copy $c_{u,v}$ by $\chi(u)$.
The gadgets are coloured as above, and each cross edge joins copies of two adjacent vertices of $G$, which have different colours.

Each copy has at most five neighbours, four from its two gadgets and one from a cross edge.
Each gadget vertex has three.
A vertex of $G'$ has a label $(u,v,\mathrm{type})$ of $2\ell+2$ bits, where the type says whether the vertex is a copy, a vertex $p$ or a vertex $q$.
The labels with the fourth, unused type are isolated vertices.
The neighbours of a label are generated by a circuit of polynomial size that reads this single label.
The circuit adds or subtracts one cyclically, changes the type, swaps the two coordinates, and evaluates the adjacency circuit of $G$ on $u,v$ to decide whether to include the cross edge.
So the neighbours are the values of a bounded list of functions of one label.
They are not given by an arbitrary adjacency oracle that reads two labels.
The extra labels and this circuitry cost polynomially in the size of the original succinct encoding.
If the label length is required to bound the length of the encoding polynomially, we pad the labels and let the added labels be isolated vertices.

\smallskip\noindent
Step 2: interpolation in a separate label alphabet.
Adjoin two distinct anchor labels.
They have no observed pair in common with the ordinary vertices; one extra tag bit suffices for this, and the other labels are padded accordingly.
Let $m$ be the label length now.
The same labels index the rows and the columns.
For each row $a$ we make a list $L(a)$ of columns.
If $a$ is a vertex of $G'$, the list consists of $a$ and of its neighbours in $G'$.
For the two anchor rows it consists of the two anchor columns.
For an unused isolated label it is either $\{a\}$, which will carry a diagonal zero, or empty, with no specified entry.
The labels in a list are distinct, and a list has at most six of them.
The observed region will be $E=\{(a,b) : b\in L(a)\}$.
The prescribed values are $0$ at the diagonal entries $(a,a)$ of the labels outside the anchor and $1$ at every edge of $G'$; on the anchor we specify the identity matrix $I_2$.

We embed all labels injectively into a field $K=\F_{2^{D}}$, where $D$ is a power of two between $m$ and $2m$.
This field admits a uniform explicit construction of polynomial size, as a tower of quadratic extensions.
Start from $\F_2$.
Suppose the field of dimension $d$ over $\F_2$ has been built, with a basis.
Its trace to $\F_2$ is a linear map, and it is nonzero because the trace polynomial has degree $2^{d-1}<2^{d}$.
Testing the basis, we find a basis vector $c$ of trace $1$.
The polynomial $X^{2}+X+c$ is irreducible for such $c$.
Indeed, the map $x\mapsto x^{2}+x$ is linear with a kernel of size two, so its image has $2^{d-1}$ elements; they all have trace zero, hence the image is the set of all elements of trace zero, and $c$ is not in it.
Adjoining a root of $X^{2}+X+c$ doubles the dimension.
We iterate these quadratic extensions up to dimension $D$.
Basic field arithmetic is polynomial in $D$, by recursive operations on binary coordinates.
A nonzero element is inverted by raising it to the power $2^{D}-2$, which takes $O(D)$ multiplications.
We choose a basis $e_1,\dots,e_D$ of $K$ over $\F_2$ that contains $1$, and we send a binary label to the element whose coordinates in this basis are the bits of the label, padded with zeros.
From now on a label is identified with its image in $K$.

For each row $a$ a circuit computes, from the label $a$ alone, the coefficients of two polynomials of degree at most six:
\[
P_a(Z)=\prod_{\zeta\in L(a)}(Z-\zeta),
\qquad
T_a(Z)=\text{the Lagrange interpolant of the prescribed bits on } L(a).
\]
For empty $L(a)$ we take $P_a=1$ and $T_a=0$.
Otherwise the elements of $L(a)$ are distinct, so the denominators in the Lagrange formula are nonzero, and $T_a$ is the ordinary interpolating polynomial of degree less than $\abs{L(a)}$.
It is computed by circuitry of polynomial size on the row alone.
On the column side we use as features the powers $b^{i}$ of the label $b$ in the same field.
Then
\[
(a,b)\in E \iff P_a(b)=0,
\qquad
F(a,b)=\ell_0\bigl(T_a(b)\bigr),
\]
where $\ell_0\colon K\to\F_2$ is a linear functional with $\ell_0(1)=1$.
All designated entries are correct: for $b\in L(a)$ the value $T_a(b)$ is the prescribed bit, which is the element $0$ or $1$ of $K$.
Elsewhere $F$ is just a Boolean candidate.

These expressions are separated, with factors of polynomial width.
Let $p_{i,j}(a)$ be the coordinate with index $j$ of the coefficient of $Z^{i}$ in $P_a$, and let $w_{i,k}(b)$ be the coordinate with index $k$ of the power $b^{i}$.
Every coordinate of $P_a(b)$, say the one with index $t$, is
\[
\sum_{i,j,k}\mu_{t,j,k}\,p_{i,j}(a)\,w_{i,k}(b) \pmod 2,
\]
where the $\mu_{t,j,k}$ are the explicit structure constants of the multiplication of $K$, defined by $e_je_k=\sum_{t}\mu_{t,j,k}e_t$.
Since $0\le i\le 6$ and $1\le j,k\le D$, the width is at most $7D^{2}$ for each coordinate.
The $D$ coordinates are the residuals that define $E$, of total width at most $7D^{3}$.
The same bound for each coordinate of $T_a(b)$, together with the linear functional $\ell_0$, gives width $O(D^{2})$ for $F$.
All feature circuits for rows and for columns have polynomial size on their own inputs, and the factors can be evaluated on the two lists of labels in time $(P+Q)\poly(m,S)$.
The residuals and the candidate are thus XORs of separated products of bits, realized by ordinary gates with low width.
The entire domain has $n=2m$ original label bits, and no further independent assignment variables have been introduced.
The two anchor rows and the two anchor columns form an observed block on which $F$ equals $I_2$, so the instance has a valid anchor.

\smallskip\noindent
Step 3: completions and colourings.
Let $M(a,b)=u_a^{T}v_b$ be a completion of width two.
Let $i$ be an ordinary vertex of $G'$ that is not isolated, and let $j$ be a neighbour.
The entries $(i,j)$ and $(j,i)$ are specified to be one, so $u_i^{T}v_j=1$ and $u_j^{T}v_i=1$.
These incident ones force both the row factor $u_i$ and the column factor $v_i$ to be nonzero.
The diagonal zero $u_i^{T}v_i=0$ then forces $v_i$ to be the unique nonzero vector perpendicular to $u_i$ in $\F_2^{2}$; the vectors perpendicular to $u_i$ form a line, and a line over $\F_2$ has one nonzero vector.
There are exactly three nonzero row vectors.
For an edge $ij$ we have $u_i^{T}v_j=1$ if and only if $u_i\neq u_j$, because $u_i^{T}v_j=0$ says that $u_i$ lies on the line perpendicular to $v_j$, which is the line spanned by $u_j$.
Since the edges are specified to be one, the map $i\mapsto u_i$ is a proper colouring of the vertices that are not isolated, with three colours.
Isolated vertices are coloured arbitrarily.
Therefore a completion of width two yields a proper 3-colouring of $G'$.

Conversely, a proper 3-colouring of $G'$ chooses for every vertex $i$ one of the three nonzero vectors as $u_i$, with distinct vectors at the ends of each edge.
Let $v_i$ be the corresponding perpendicular vector.
Every designated entry is then satisfied: the diagonal entries are zero, and the entries at the edges are one by the criterion above.
The two anchor labels are disjoint from the vertices, and we set their row factors and their column factors to the two unit vectors, independently of the colouring.
This gives $I_2$ on the anchor, which is already observed in every instance.
The other labels carry no additional constraints.
A matrix of width two that agrees with $F$ on $E$ therefore exists.

No observed pair joins an ordinary label to an anchor label.
So for the ordinary rows and columns the domains obtained from the anchor, when no singleton is learned, are the full factor spaces of dimension two.
The condition of two free bits is indeed met: each of these factors has two free bits.
This proves the equivalence, with at most six observed entries in every row and column.

\smallskip\noindent
Membership in $\NEXP$.
Guess all $2(P+Q)$ binary coordinates of the factors, and check all $PQ$ pairs with the supplied circuits; the anchor check is easy.
The label lengths are at most polynomial in the length of the input encoding, so this is a nondeterministic computation in exponential time.
\end{proof}

The theorem has a conditional consequence for the running time of general repair algorithms.
For comparison, the counting algorithm of \cref{src:6.2} runs in time $2^{n-\Omega(n/\log n)}$ on the $n=2m$ original label bits when the total width is polynomial.

\begin{corollary}\label{src:20.1:cor1}
A deterministic algorithm that runs in time $2^{\poly(m,S)}$ on all instances of the succinct rank-two repair problem would imply $\mathsf{EXP}=\NEXP$.
In particular, a generic repair solver with running time $2^{n-\Omega(n/\log n)}$ would imply $\mathsf{EXP}=\NEXP$.
\end{corollary}

\begin{proof}
The length of an instance is polynomial in $m$ and $S$, so such an algorithm runs in deterministic exponential time.
By \cref{src:20.1:thm1} the problem is $\NEXP$-complete under polynomial-time reductions, and $\NEXP\subseteq\mathsf{EXP}$ follows.
A solver with running time $2^{n-\Omega(n/\log n)}$ is a special case, because $n=2m$.
\end{proof}

\begin{remark}\label{src:20.1:rem1}
\Cref{src:20.1:cor1} is a conditional complexity consequence of the reduction to the completion problem.
It is not an unconditional lower bound on running time.
It does not conflict with the fact that sparse counting is easy on these instances, with nondeterministic verification of a guessed completion, or with stronger algorithms for special gate DAGs.
It explains why the boundary at one free bit, where \cref{src:6.6} reduces to 2-SAT, is structural.

The $\NEXP$ statement uses the succinct encoding of the input.
For factor arrays that are written out explicitly, the same reduction at least gives hardness of the general rank-two search format.
\end{remark}

\subsection{Observed minors and compatibility around cycles}
\label{sec:src:20.1.2}

A completion of rank at most $r$ exists only if every fully observed minor of size $r+1$ vanishes.
One may ask whether this local condition is also sufficient, at least when the observed entries contain invertible $r\times r$ minors that can serve as pivots.
The following example shows that it is not.
As before all matrices are over $\F_2$.

\begin{example}\label{src:20.1:ex1}
Let $r\ge 2$.
Take three disjoint groups of $r$ rows and three disjoint groups of $r$ columns, and number the groups of each kind by the types $0,1,2$.
We observe six complete $r\times r$ blocks, namely those whose pair of a row type and a column type is one of
\[
(0,0),\quad (1,0),\quad (1,1),\quad (2,1),\quad (2,2),\quad (0,2).
\]
These pairs form a cycle of length six in the bipartite graph between the row types and the column types.
Set five blocks to the identity matrix $I_r$ and the block $(0,2)$ to a permutation matrix different from the identity.
Each block has rank $r$.

There is no completion of rank $r$.
Suppose $M=UV^{T}$ is one, where $U$ and $V$ have $r$ columns.
Let $U_s$ be the $r\times r$ matrix formed by the rows of $U$ in the row group of type $s$, and let $V_t$ be formed in the same way from the column group of type $t$.
The block of types $(s,t)$ of $M$ is $U_sV_t^{T}$.
Every observed block has rank $r$, so the factor matrices $U_s$ and $V_t$ of all groups are invertible.
The equations on the five identity blocks are
\[
U_0V_0^{T}=U_1V_0^{T}=U_1V_1^{T}=U_2V_1^{T}=U_2V_2^{T}=I_r .
\]
They force all row matrices to be equal, $U_0=U_1=U_2$, and all column matrices to be the inverse transpose of this common matrix.
The sixth block would then be $U_0V_2^{T}=I_r$, a contradiction.

There is also no fully observed minor of size $(r+1)\times(r+1)$.
A set of more than $r$ rows meets two distinct row types, and a set of more than $r$ columns meets two distinct column types.
If all entries of the minor were observed, these two row types and two column types would form a complete cycle of length four among the observed pairs of types.
The cycle of length six contains no such cycle.

Thus the vanishing of all large minors that are in fact observed is not enough, even with local nonsingular pivots.
The missing information is the compatibility of the blocks around cycles.
\end{example}

\subsection{A circuit class on a prescribed split}
\label{sec:src:20.2}

The second result of this section uses the counting theorem in the opposite direction, to prove a lower bound.
The counting algorithm of \cref{src:6.2} works with one balanced split of the input bits into two halves, and the circuits it counts are parities of products of a function of the first half and a function of the second half.
The lower bound is for circuits built from this form on one fixed split.

Write $\mathcal{B}$ for the Boolean circuits
\[
B(x,y)=\bigoplus_{j}A_j(x)D_j(y)
\]
on one prescribed balanced split $(x,y)$ of the inputs at each input length.
The local features $A_j$ and $D_j$ are arbitrary circuits, each on its own half, and the size of $B$ charges all the local feature DAGs and their encodings.
On this split the class is closed under AND, with the product representation
\[
\Bigl(\bigoplus_{i}A_iD_i\Bigr)\Bigl(\bigoplus_{j}C_jE_j\Bigr)=\bigoplus_{i,j}(A_iC_j)(D_iE_j),
\]
and under NOT, by adding the separated constant one.
Parities of original input variables are sums of two separated features.
With sharing of subcircuits these operations have polynomial cost in the size of the descriptions.
\Cref{src:21.2:lem1} states these closure properties with their proofs.

This is not closure under arbitrary restrictions of the inputs.
An unrestricted circuit on one half, multiplied by the constant one on the other half, is in $\mathcal{B}$, and it becomes an ordinary circuit on that half when all the other input bits are fixed (\cref{src:21.2:rem1}).
A reduction from counting to a lower bound must therefore preserve the balanced split.
The exact count of \cref{src:6.2} supplies the counting engine.
The next section carries the reduction out and proves a lower bound for exact majorities, and for sparse symmetric functions, of circuits in $\mathcal{B}$ (\cref{src:21:thm1}).

\section{A lower bound for sparse symmetric gates over a prescribed input split}
\label{sec:src:21}

\Cref{src:6.2} counts the satisfying assignments of a parity of products $\bigoplus_j A_j(x)D_j(y)$ faster than exhaustive search.
The features $A_j$ and $D_j$ may be arbitrary circuits, as long as each of them reads only its own half of a balanced split of the inputs.
In this section we use that algorithm to prove a circuit lower bound, as announced in \cref{sec:src:20.2}.
Let $\mathcal{B}$ be the class of such parities on one prescribed split.
The result, \cref{src:21:thm1}, says that for every fixed $k$ some language in $\QuasiNP$ has no circuits of size $O(n^{(\log n)^{k}})$ that consist of one exact majority gate applied to circuits from $\mathcal{B}$.
The same holds when the output gate is any symmetric gate that accepts a bounded number of Hamming weights.

The proof adapts the architecture of Vyas and Williams \cite{VW23}.
Three of their statements are imported: a PCP reduction to independent sets, a gap amplification by a deterministic list of samples, and a transfer from algorithms to lower bounds through a time hierarchy.
We do not reprove them.

The new work is caused by the split.
The class $\mathcal{B}$ is defined with respect to one prescribed balanced split of the inputs, and it is not closed under restrictions: its closure under arbitrary restrictions contains all of $\Ppoly$ (\cref{src:21.2:rem1}).
A literal application of the published transfer, with only closure under AND, NOT and parities at hand, would leave unchecked a step in which inputs are fixed and padded.
We replace that step by an explicit encoding in which every restriction leaves the same number of live inputs on the two sides of the split.
We also keep separate exponents for the size of the instance, the padding, the witness circuit, the gap of the PCP and the gap of the promise.

The theorem is a lower bound for a restricted class of Boolean circuits.
It is not a statement about unrestricted circuits, and it does not come from the identity tests over the integers or over finite fields.
The last subsection, \cref{sec:src:21.10}, explains what an unrestricted statement over a fixed finite field would need, and why the algorithms of this paper do not provide it.

\subsection{The circuit class and the statement}
\label{sec:src:21.1}

The counting algorithm works with one balanced split of the inputs, and the lower bound depends on this split.
We therefore make the split part of the circuit model.
Throughout this section $\log$ is the logarithm to base two.

\begin{definition}\label{src:21.1:def1}
The inputs of a circuit form an ordered list $z$.
At each input length one balanced split $z=(x,y)$ of this list is prescribed, into a left half $x$ and a right half $y$.
For an even number $n$ of inputs both halves have $n/2$ variables.
The class $\mathcal{B}$ consists of the explicitly given circuits
\begin{equation}\label{eq:S23:class}
B(x,y)=\bigoplus_{j=1}^{r}A_j(x)D_j(y).
\end{equation}
We call the $A_j$ and the $D_j$ the local features of $B$, and $r$ its width.
The local features are arbitrary Boolean DAGs on their own halves.
Local sharing is allowed: the features on one half may have gates in common.
The size of $B$ includes the encodings of the gates, wires and indices of the local features, and the outer expression.
\end{definition}

For example, the inner product $x_1y_1\oplus\dots\oplus x_{n/2}y_{n/2}$ is a circuit in $\mathcal{B}$ of width $n/2$ whose local features are single variables.
At the other extreme, any Boolean circuit that reads only the left half is in $\mathcal{B}$ with width one, with the constant one as its feature on the right half.

The output gates that we allow are symmetric gates that accept few Hamming weights.
The basic case is a gate that tests whether the number of ones among its inputs equals a given integer.

\begin{definition}\label{src:21.1:def2}
An exact majority gate with $q$ inputs and an integer threshold $u$ outputs one when the number of ones among its inputs equals $u$, and zero otherwise.
A circuit in $\EMAJ\circ\mathcal{B}$ is an exact majority gate applied to bottom circuits $C_1,\dots,C_q\in\mathcal{B}$,
\[
U(z)=\Bigl[\,\sum_{j=1}^{q}C_j(z)=u\Bigr],
\]
where the bracket is one when the equation inside holds and zero otherwise.
Every bottom circuit in such a composition uses the same prescribed split.
The size of $U$ is the total size of its bottom circuits together with the encoding of the threshold.

More generally, a symmetric gate is a gate whose output depends only on the number of ones among its inputs, their Hamming weight.
We consider fixed families of symmetric gates in which every gate accepts at most $s$ values of the Hamming weight, for a fixed integer $s$.
We call $s$ the sparsity bound of the family.
Circuits with such a gate on top of bottom circuits from $\mathcal{B}$ on a common split are defined in the same way, and so is their size.
\end{definition}

\begin{definition}\label{src:21.1:def3}
Let $\mathcal{C}$ be a class of circuits and $t(n)$ a function.
A language $L$ belongs to $\SIZE_{\mathcal{C}}(t(n))$ when, for every $n$, some circuit from $\mathcal{C}$ of size at most $t(n)$ accepts the inputs of length $n$ that lie in $L$ and no others.
We write $\SIZE_{\mathcal{C}}(O(t(n)))$ for the union of the classes $\SIZE_{\mathcal{C}}(c\,t(n))$ over all constants $c$, and $\SIZE(t(n))$, without subscript, for ordinary Boolean circuits.
The class $\QuasiNP$ consists of the languages that a nondeterministic machine decides in quasi-polynomial time $n^{(\log n)^{c}}$, for some constant $c$.
A size bound of the form $n^{(\log n)^{k}}$ is called a quasi-polynomial cap, and for short the cap $k$.
\end{definition}

The theorem says that in this model no fixed quasi-polynomial cap suffices for all of $\QuasiNP$.

\begin{headline}
\begin{theorem}\label{src:21:thm1}
For every fixed integer $k\ge 1$,
\begin{equation}\label{eq:S23:main}
\QuasiNP\not\subseteq\SIZE_{\EMAJ\circ\mathcal{B}}\bigl(O(n^{(\log n)^{k}})\bigr).
\end{equation}
The same statement holds with $\EMAJ$ replaced by any fixed family of symmetric gates accepting only $O(1)$ Hamming weights.
More precisely, for a fixed cap $k$ one may choose a language that is hard for $\EMAJ\circ\mathcal{B}$ at the cap $k+1$, that is, a language in $\QuasiNP$ outside $\SIZE_{\EMAJ\circ\mathcal{B}}\bigl(O(n^{(\log n)^{k+1}})\bigr)$.
That single language defeats the circuits of cap $k$ for every fixed sparsity bound and every such family of output gates.
\end{theorem}
\end{headline}

\begin{remark}\label{src:21.1:rem1}
The quantifiers in \cref{src:21:thm1} are as follows.
For each fixed cap there is a language in $\QuasiNP$ that exceeds that cap on infinitely many input lengths.
The language, and the exponent of its quasi-polynomial time bound, may depend on the cap.
The theorem does not assert that one common language lies outside the union of all quasi-polynomial caps.
In the second assertion one language serves all sparsity bounds and all families of output gates, but the lengths at which a bound fails, and the thresholds from which the estimates hold, need not be uniform across those families.

The theorem is a lower bound for a restricted class of Boolean circuits.
It is not a lower bound for unrestricted circuits, it is not a consequence over a finite field of the kind obtained in \cite{CGGM26}, and it is not a separation derived from integer identity testing.
\end{remark}

The proof adapts the architecture of \cite{VW23}.
Lemmas 2 and 3 and Theorem 5 of that paper are the external ingredients; we state them in \cref{sec:src:21.3}, with the numbering of the final journal version.
Its Theorem 7 is the transfer that motivates ours.
What is proved here is the encoding that preserves the partition of the inputs, and the separation of the exponents for the instance, the padding, the witness, the gap of the PCP and the large gap of the promise.
The padding is treated in \cite{VW23} in a terse passage of its Lemma 10; we do not present that passage as a result newly proved here, and we do not take it as permission to discard the description of a circuit.
The counting algorithm is \cref{src:6.2}.
The integer identity tests of \cref{src:5.9,src:5.11} are not used.
In this way the section completes the statement of \cref{sec:src:20.2} without closing the class $\mathcal{B}$ under arbitrary restrictions.

\subsection{Closure properties and counting}
\label{sec:src:21.2}\label{sec:src:21.2.1}

The proof uses three facts about the class $\mathcal{B}$.
Firstly, on a common split the class is closed under the Boolean operations that the verification needs.
Secondly, its circuits can be counted faster than exhaustive search.
Thirdly, the class is not closed under restrictions of the inputs, and this is what the rest of the proof has to work around.

The closure properties come from one identity: over $\F_2$ a product of two parities of separated products is again a parity of separated products, because the features on the same half can be multiplied together.

\begin{lemma}\label{src:21.2:lem1}
Let $B=\bigoplus_{i}A_iD_i$ and $B'=\bigoplus_{j}C_jE_j$ be circuits in $\mathcal{B}$ on a common split $(x,y)$, where the $A_i$ and $C_j$ read $x$ and the $D_i$ and $E_j$ read $y$.
\begin{enumerate}[label=(\roman*)]
\item The conjunction of $B$ and $B'$ is in $\mathcal{B}$, by the identity
\begin{equation}\label{eq:S23:product}
\Bigl(\bigoplus_{i}A_iD_i\Bigr)\Bigl(\bigoplus_{j}C_jE_j\Bigr)=\bigoplus_{i,j}(A_iC_j)(D_iE_j).
\end{equation}
\item The function that is one on all inputs is in $\mathcal{B}$, with width one.
\item The negation of $B$ is in $\mathcal{B}$. It is obtained by adding the separated constant one as a further term.
\item Any parity of selected original variables is in $\mathcal{B}$. It has a uniformly constructible representation with two terms, one local parity on each side.
\end{enumerate}
Under these operations the number of terms and the size of the feature circuits grow polynomially, with local subcircuits reused.
\end{lemma}

\begin{proof}
Over $\F_2$ the conjunction is the product and the parity is the sum.
For (i), distribute the product over the two sums.
The term with indices $i,j$ is $A_iD_iC_jE_j=(A_iC_j)(D_iE_j)$, and $A_iC_j$ reads only $x$ while $D_iE_j$ reads only $y$.
The circuit for the features on $x$ consists of the two given circuits on $x$ and of one AND gate for each pair $(i,j)$, and the same holds on $y$.
If $B$ and $B'$ have widths $r$ and $r'$, the product has width $rr'$, and its size exceeds the sum of the two sizes by the description of $rr'$ gates on each side and of the $rr'$ outer terms.

For (ii), the constant one is the product of the constant one on $x$ and the constant one on $y$.
For (iii), $\neg B=B\oplus 1$, and by (ii) the constant one is one further separated term.
For (iv), split the selected variables into those in $x$ and those in $y$, and let $\pi_x(x)$ and $\pi_y(y)$ be the parities of the two parts.
The parity of all selected variables is $\pi_x(x)\cdot 1\oplus 1\cdot\pi_y(y)$.
The local parities are written down directly from the list of selected variables.
\end{proof}

Since a disjunction is the negation of a conjunction of negations, the lemma also gives closure under OR.
A product of a fixed number of circuits in $\mathcal{B}$ is in $\mathcal{B}$ with size polynomial in the sizes of the factors, by repeated use of \eqref{eq:S23:product}.

The counting algorithm is a special case of \cref{src:6.2}.
A circuit in $\mathcal{B}$ is one condition in the sense of that theorem, and its local features are the separated factors.
We state the consequence in the weak form that the proof needs.

\begin{corollary}\label{src:21.2:cor1}
There is a deterministic algorithm that computes the exact number of satisfying assignments of a circuit in $\mathcal{B}$ with $n$ inputs and size at most $2^{n^{1/4}}$ in time
\begin{equation}\label{eq:S23:count-time}
2^{\,n-n^{1/4}}
\end{equation}
for all sufficiently large $n$.
\end{corollary}

\begin{proof}
Let $n$ be even, and let $B=\bigoplus_{j=1}^{r}A_jD_j$ have size $s\le 2^{n^{1/4}}$.
We apply \cref{src:6.2} to the two lists of all assignments of the halves $x$ and $y$, with the single condition $B(x,y)=0$.
Its separated factors are the vectors $(A_j(x))_j$ and $(D_j(y))_j$, of width $r$.
The lists of factors are built by evaluating the local features on all $2^{n/2}$ assignments of each half, which costs $2^{n/2}\poly(s,n)$.
Since $r\le s\le 2^{n^{1/4}}$, the width satisfies $\log(r+2)=o(n/\log n)$, so the theorem applies.
Its parameter is
\[
\tau=\Bigl\lfloor\frac{n/2}{1024\log(r+3)}\Bigr\rfloor=\Omega(n^{3/4}),
\]
and its running time is $2^{n-2\tau}\poly(n)+2^{n/2+n/40+o(n)}$.
The saving of the theorem at this size is therefore $\Omega(n^{3/4})$ in the exponent.
The bound \eqref{eq:S23:count-time} uses only a deliberately weaker consequence, and the cost of building the lists is absorbed.

The theorem returns the number of zeros of $B$.
The exact count of ones follows by subtracting the zero count from $2^{n}$, or by complementing the output with \cref{src:21.2:lem1}.
An odd length can be handled by adding one unused input bit and dividing the count by two.
Because the true saving is $\Omega(n^{3/4})$, this does not affect \eqref{eq:S23:count-time} for large $n$, and it does not change the asymptotic conclusion used below.
\end{proof}

The third fact is negative, and it is the reason why the published transfer cannot be quoted as it stands.

\begin{remark}\label{src:21.2:rem1}
Closure under arbitrary restrictions would be invalid for $\mathcal{B}$.
For any unrestricted Boolean circuit $C$ on $m$ inputs, the function $C(x)\cdot 1(y)$ is a circuit in $\mathcal{B}$ of width one on $2m$ inputs.
Fixing the entire half $y$ leaves $C$.
Thus the closure, under arbitrary restrictions, of the circuits in $\mathcal{B}$ of polynomial size contains all of $\Ppoly$.
The reverse containment is immediate, since a restriction of a circuit in $\mathcal{B}$ is an ordinary circuit of no larger size.
So one cannot add closure under unrestricted restrictions as a harmless technical convention: with that convention the circuits of polynomial size would compute all of $\Ppoly$.

We use only restrictions that are explicitly balanced.
In the encoding of \cref{sec:src:21.5} the control bits may be numerous, but the embedding reserves equal numbers of live coordinates in the two halves before those controls are fixed.
After such a restriction every local feature still reads one side only, so the restricted circuit is a circuit in $\mathcal{B}$ for the split of the live inputs.
This is a property of one encoding, which we prove.
It is not a general theorem about restrictions.
\end{remark}

\subsection{The imported results}
\label{sec:src:21.3}

We use three published facts, in the scope indicated below.
All three are taken from \cite{VW23}.
We state them in the form in which they are applied.

The first one turns the question whether a circuit accepts an input into a question about independent sets in a graph.
It comes from a PCP, and the integer $r$ controls the gap: the independent sets that belong to rejected inputs are larger, by a factor $2^{r}$, than those that belong to inputs the circuit accepts.

\begin{lemma}[{\cite[Lemma 3]{VW23}}]\label{src:21.3:lem1}
Let $D$ be a Boolean circuit with $n$ inputs and size $m>n$, and let $r$ be an integer.
In time $\poly(m,2^{r})$ one obtains a graph $G_D$ with $\poly(m,2^{r})$ vertices, an integer $a\ge 1$, and for each vertex of $G_D$ a set of parity-value conditions.
A condition is a pair $(\ell,b)$, where $\ell$ names a known parity $\mathrm{ENC}_{\ell}(x)$ of the input bits and $b$ is a bit.
Each input $x$ induces forbidden vertices through these conditions: a vertex is forbidden for $x$ when $\mathrm{ENC}_{\ell}(x)\neq b$ for one of its conditions $(\ell,b)$.
A set of vertices is allowed for $x$ when it contains no vertex that is forbidden for $x$.
\begin{enumerate}[label=(\roman*)]
\item If $D(x)=0$, an independent set of $G_D$ of size $a$ that is allowed for $x$ is uniformly constructible, from $D$, $r$ and $x$, in time $\poly(m,2^{r})$.
\item If $D(x)=1$, every independent set of $G_D$ that is allowed for $x$ has size at most $a/2^{r}$.
\end{enumerate}
\end{lemma}

The second fact amplifies a gap of one half to a gap close to one.
The acceptance density of a circuit is the fraction of its inputs that it accepts.

\begin{lemma}[{\cite[Lemma 2]{VW23}}]\label{src:21.3:lem2}
Let $m$ and $G$ be positive integers.
There is a deterministic list of strings in $\{0,1\}^{m}$, computed from a seed of length $m+O(\log G)$, with the following property.
For every set that contains at least half of the strings of $\{0,1\}^{m}$, the list hits the set for all seeds except a fraction of at most $1/G$ of them.
The list and the circuit that computes it from the seed have size polynomial in $m$ and $\log G$.

Consequently, let $C$ be a circuit with $m$ inputs, and let $D$ be the circuit which reads a seed and outputs the OR of the values of $C$ on the strings of the list.
If $C$ is unsatisfiable, then so is $D$.
If $C$ has acceptance density at least one half, then $D$ has acceptance density at least $1-1/G$.
\end{lemma}

The third fact is the transfer from an algorithm to a lower bound.
Its hypothesis is an algorithm for a gap version of unsatisfiability, called GAP-UNSAT: unsatisfiable circuits must be accepted, circuits that accept at least half of their inputs must be rejected, and nothing is asked on the remaining circuits.

\begin{theorem}[{\cite[Theorem 5]{VW23}}]\label{src:21.3:thm1}
Suppose that for some fixed $\eta>0$ there is a nondeterministic algorithm for GAP-UNSAT on all circuits with $m$ inputs and size at most $2^{m^{\eta}}$, with running time $2^{m-m^{\eta}}$.
That is, the algorithm has an accepting computation on every unsatisfiable circuit, and it has no accepting computation on any circuit with acceptance density at least one half.
Then $\QuasiNP$ has lower bounds against every fixed quasi-polynomial cap for ordinary circuits: for every fixed $c\ge 1$,
\[
\QuasiNP\not\subseteq\SIZE\bigl(n^{(\log n)^{c}}\bigr).
\]
\end{theorem}

In \cite{VW23} the last theorem is attributed to Murray and Williams.

The argument that follows invokes these three statements as external theorems.
Its new work concerns the encoding of the restricted circuits and all quantitative costs.
It does not reprove the PCP or the time hierarchy.

\subsection{The exponents and the plan of the proof}
\label{sec:src:21.4}

We begin the proof of the first assertion of \cref{src:21:thm1}.
Assume, for a contradiction, that \eqref{eq:S23:main} fails for a fixed $k$, and put $\mathcal{H}=\EMAJ\circ\mathcal{B}$.
The assumption says that every language in $\QuasiNP$ has $\mathcal{H}$-circuits of size $O(n^{(\log n)^{k}})$.
The statements below that carry this assumption are steps of the proof by contradiction; the other statements hold unconditionally.

From the assumption we build a nondeterministic algorithm for GAP-UNSAT on unrestricted circuits that is fast enough for \cref{src:21.3:thm1}.
That theorem then produces a language in $\QuasiNP$ without ordinary circuits of some quasi-polynomial size, while the assumption gives every language in $\QuasiNP$ circuits of smaller size.
The algorithm treats a circuit $D$ on $n$ bits in the following way.
By \cref{src:21.3:lem1}, each input $x$ with $D(x)=0$ has a large allowed independent set in the graph $G_D$, and each input with $D(x)=1$ has only small ones.
The function that sends $x$ and a vertex to the membership bit of that vertex in the set chosen for $x$ can be computed in quasi-polynomial time, so by the assumption it has a small $\mathcal{H}$-circuit.
The algorithm guesses such a circuit.
It then checks, by exact counts over all $x$ with the algorithm of \cref{src:21.2:cor1}, that the guessed circuit describes an allowed independent set for every $x$, and that these sets are large in total.
If $D$ is unsatisfiable an honest guess passes.
If $D$ accepts almost all inputs, no guess can pass, because for almost all $x$ the sets are small.

Several quantities occur in this argument: the size of the input circuit, the length to which the inputs of the witness language are padded, the size of the witness circuit, the gap of the PCP, the gap in the promise, and the saving of the counting algorithm.
Each has its own exponent, and we do not use one common letter for them.
Define
\begin{equation}\label{eq:S23:parameters}
\begin{tabular}{@{}cll@{}}
\toprule
symbol & value & role\\
\midrule
$p$ & $1/[64(k+2)]$ & exponent of the padding length\\
$\delta$ & $p/2$ & exponent of the size of the input circuit\\
$\omega$ & $p(k+1)<1/64$ & exponent of the honest witness circuit\\
$\zeta$ & $3/128$ & cap on the nondeterministic guess of the witness\\
$\gamma$ & $1/32$ & exponent of the PCP amplification\\
$\beta$ & $1/16$ & exponent of the promise with a large gap\\
$\sigma$ & $1/4$ & exponent of the available saving in counting\\
\bottomrule
\end{tabular}
\end{equation}
The inequalities used are
\begin{equation}\label{eq:S23:inequalities}
0<\delta<p,\qquad \omega<\zeta<\gamma<\beta<\sigma<1.
\end{equation}
All of them are strict, and the exponents are constants that depend at most on the assumed cap $k$.
The values are conservative; optimizing them is unnecessary for the separation.

The inequalities have the following roles.
The inequality $\delta<p$ lets the description of the input circuit fit into the padded input, and $\omega<\zeta$ lets the witness circuit that the assumption provides fit under the cap on the guess.
The verification overcounts by a factor that is polynomial in the size of the guess; the gap of the PCP beats this factor because $\zeta<\gamma$.
When $D$ accepts almost all inputs, the few inputs that it rejects may each contribute as much as the size of the graph, which is polynomial in the gap of the PCP, and the gap of the promise beats this because $\gamma<\beta$.
Lastly, $\beta<\sigma$ keeps the cost of creating a large gap, and the number of counts, below the saving of the counting algorithm.

The intermediate goal is an algorithm for a promise with a large gap.

\begin{proposition}\label{src:21.4:prop1}
Assume that \eqref{eq:S23:main} fails for $k$.
There is a nondeterministic algorithm with the following properties for every sufficiently large even $n$.
Its input is a Boolean circuit $D$ on $n$ bits of size at most $2^{n^{\delta}}$.
It distinguishes unsatisfiable circuits from circuits with acceptance density at least
\begin{equation}\label{eq:S23:gap}
1-1/G(n),\qquad G(n)=2^{\lceil n^{\beta}\rceil},
\end{equation}
in time $2^{n-\Omega(n^{\sigma})}$: if $D$ is unsatisfiable, some computation accepts, and if $D$ has acceptance density at least $1-1/G(n)$, no computation accepts.
\end{proposition}

The proof of the proposition occupies \cref{sec:src:21.5,sec:src:21.6}.
\Cref{sec:src:21.7} then reduces the gap to one half and concludes.

\subsection{A uniform witness language with balanced live inputs}
\label{sec:src:21.5}

To use the assumption we need one fixed language in $\QuasiNP$ whose circuits contain, for every input circuit $D$, a circuit for the independent sets attached to $D$.
Two points need care.
Firstly, the description of $D$ has to be part of the input of the language.
Secondly, when the description of $D$ and the other control bits are later fixed, the inputs that remain live have to be divided equally between the two halves of the prescribed split.

Fix an even $n$ and a circuit $D$ on $n$ bits of size at most $2^{n^{\delta}}$.
We apply the PCP reduction of \cref{src:21.3:lem1} with
\begin{equation}\label{eq:S23:pcp-parameter}
r_n=\lceil n^{\gamma}\rceil,\qquad H(n)=2^{r_n}.
\end{equation}
That lemma requires a circuit whose size exceeds its input length.
If necessary we pad $D$ internally with $O(n)$ harmless gates to achieve this; the padding also makes the constraint satisfaction problem of the computation nonempty.
In the PCP construction the integer $a$ is the number of clauses after repetition, so this ensures $a\ge 1$.
The original description of $D$ remains the input of the uniform language defined below.
The internal padded size is still $2^{O(n^{\delta})}$, and all polynomial bounds on resources are unchanged.

The reduction gives a graph $G_D$ with $v\le\poly(H(n))$ vertices.
Indeed the graph has size polynomial in $H(n)$ and in the size of the circuit, and the latter is below $H(n)$ for large $n$ because $\delta<p<1/64<\gamma$.
The hidden polynomial is fixed by the published reduction.
Choose a fixed integer $c_0$ so that an even number
\begin{equation}\label{eq:S23:index-bits}
I_n=2\,\bigl\lceil c_0\bigl(n^{\gamma}+\log(n+2)+1\bigr)\bigr\rceil
\end{equation}
of index bits encodes every vertex, for all sufficiently large $n$.
We may enlarge $c_0$, or handle finitely many short lengths directly.
The number $I_n$ is even because an index will be cut into two halves.

We define a total deterministic function $A_D(x,i)$ of an input $x\in\{0,1\}^{n}$ and an index $i\in\{0,1\}^{I_n}$.
If $D(x)=0$, run the published algorithm that constructs the witness, that is, the allowed independent set of size $a$ of \cref{src:21.3:lem1}, and return the membership bit of the vertex $i$ in it.
If $D(x)=1$, or if the index is out of range, return zero.
This takes time $2^{O(n^{\gamma})}$, uniformly, given the full description of $D$.

The description of $D$ is not advice hidden in a language that reads only $(x,i)$.
We introduce a single padded language $\Lambda$ whose inputs contain $D$, the metadata, $x$ and $i$.
On a valid encoding of parameter $n$ it outputs $\neg A_D(x,i)$.
The input length selected for the parameter $n$ is
\begin{equation}\label{eq:S23:padded-length}
L_n=2^{\lceil n^{p}\rceil+1}.
\end{equation}
The parameter $n$ is even.
The left half of an input contains a header that encodes $n$, then the $n/2$ bits $x_L$ and the $I_n/2$ bits $i_L$, then a self-delimiting description of $D$, and fixed padding slots.
The right half contains $x_R$ and $i_R$, of those same lengths, and fixed padding slots.
Here $x=(x_L,x_R)$ and $i=(i_L,i_R)$.
The encoded circuit has length at most $2^{O(n^{\delta})}$ and $\delta<p$, so all control data fit in the reserved portion of the left half for sufficiently large $n$.

The parsing convention is fully uniform.
On an input of even length $L$, reserve $\lceil\log L\rceil$ header positions at the beginning of the left half, and interpret them as the binary value $n$.
Reject a malformed or odd $n$, a parameter with $n^{p}>\log L$, and a layout that does not fit.
The remaining slot lengths are determined by $n$.
Reserve $2^{\lceil 2n^{\delta}\rceil}$ bits for a self-delimiting description of a circuit, and reject if its claimed size exceeds $2^{n^{\delta}}$.
Padding positions may be required to be zero.
Compute the designated total function on every valid encoding, and reject otherwise; inputs of odd length are rejected as well.
Thresholds that involve rational powers can be checked with integer arithmetic after raising both sides to fixed integer powers, and the ceilings introduce only constant slack.

\begin{lemma}\label{src:21.5:lem1}
The language $\Lambda$ is decided deterministically in time quasi-polynomial in the input length $L$.
In particular $\Lambda$ is one fixed uniform language in $\QuasiNP$, for the assumed fixed $k$, which covers all $D$, $n$, $x$ and $i$.
\end{lemma}

\begin{proof}
For valid inputs the test $n^{p}\le\log L$ gives
\begin{equation}\label{eq:S23:gamma-bound}
n^{\gamma}\le(\log L)^{\gamma/p}=(\log L)^{2(k+2)},
\end{equation}
since $\gamma/p=64(k+2)/32$.
The parsing takes time polynomial in $L$.
The computation of $A_D(x,i)$ takes time $2^{O(n^{\gamma})}$.
The parsing and the witness computation therefore take time
\begin{equation}\label{eq:S23:language-time}
2^{O((\log L)^{2(k+2)})},
\end{equation}
which is quasi-polynomial in $L$.
A deterministic machine is a nondeterministic machine, so $\Lambda\in\QuasiNP$.
\end{proof}

The assumption now provides small circuits for $\Lambda$, and fixing the control bits turns them into circuits for the witness function of a single $D$.

\begin{lemma}\label{src:21.5:lem2}
Assume that \eqref{eq:S23:main} fails for $k$.
Then for every sufficiently large even $n$ and every circuit $D$ on $n$ bits of size at most $2^{n^{\delta}}$ there is an $\mathcal{H}$-circuit $U_D(x,i)$ that computes $\neg A_D(x,i)$, of size
\begin{equation}\label{eq:S23:honest-size}
O\bigl(L_n^{(\log L_n)^{k}}\bigr)=2^{O(n^{p(k+1)})}=2^{O(n^{\omega})},
\end{equation}
on the inputs $(x,i)$ with the split
\begin{equation}\label{eq:S23:live-split}
(x_L,i_L)\ \mid\ (x_R,i_R),
\end{equation}
whose two sides have equal lengths.
The implied constants do not depend on $D$.
\end{lemma}

\begin{proof}
The length $L_n$ is even, and $\log L_n=\lceil n^{p}\rceil+1\ge n^{p}$, so the parameter $n$ is admitted at this length.
For large $n$ the header can hold the value $n$, the description of $D$ fits into its slot, and the layout fits into the two halves, as explained above.
So every $D$, $x$ and $i$ has a valid encoding of length $L_n$.

By \cref{src:21.5:lem1} and the assumption, $\Lambda$ has $\mathcal{H}$-circuits at length $L_n$ of size $O(L_n^{(\log L_n)^{k}})$.
Since $L_n^{(\log L_n)^{k}}=2^{(\log L_n)^{k+1}}$ and $\log L_n=\lceil n^{p}\rceil+1$, this is \eqref{eq:S23:honest-size}.
In such a circuit, fix the inputs of the header, of the circuit description and of the padding to the values that encode $n$ and $D$.
The remaining live inputs are exactly \eqref{eq:S23:live-split}, with $n/2+I_n/2$ positions on each side.
Every local feature of every bottom circuit read one half only, so every restricted local feature is still local to its designated side.
Reindexing the remaining inputs gives a valid $\mathcal{H}$-circuit $U_D(x,i)$ of the same asymptotic size, and by the definition of $\Lambda$ it computes $\neg A_D(x,i)$.
No closure under arbitrary restrictions is invoked.
\end{proof}

When a vertex index is fixed later, exactly $I_n/2$ positions disappear from each half, and what is left is the prescribed split $x_L\mid x_R$.

Only even lengths are claimed for the algorithm of \cref{src:21.4:prop1}.
\Cref{sec:src:21.7} chooses an even output length of the sampler for every original input length.
We do not infer the slightly stronger promise $1-1/G(n+1)$ from $1-1/G(n)$ by adjoining an unused bit.

\subsection{Verification with counts on the balanced split}
\label{sec:src:21.6}\label{sec:src:21.6.1}

We now describe the algorithm of \cref{src:21.4:prop1}.
Its input is a circuit $D$ on $n$ bits of size at most $2^{n^{\delta}}$, with $n$ even and large.
The algorithm computes the graph $G_D$, the integer $a$ and the conditions of \cref{src:21.3:lem1} for the parameter $r_n$, guesses a circuit that is meant to be $U_D$, and verifies the guess with exact counts.

A guess cannot be trusted.
The verification has to reject every guess when $D$ accepts almost all inputs, and it may only count circuits in $\mathcal{B}$ on the balanced split.
The device that achieves both is a square.
The guessed circuit has an exact majority gate on top, which outputs one when a sum of bits equals a threshold.
The square of the difference between the sum and the threshold is a nonnegative integer, it is positive when the gate outputs zero, and it expands into a signed sum of circuits in $\mathcal{B}$.
A sum of nonnegative terms vanishes only if every term vanishes.
So a property that should hold for all $x$ at once can be tested by one exact sum over $x$.

The algorithm guesses an $\mathcal{H}$-circuit $U(x,i)$ of encoded size at most
\begin{equation}\label{eq:S23:guess-cap}
W(n)=2^{\lceil n^{\zeta}\rceil}.
\end{equation}
The honest circuit of \eqref{eq:S23:honest-size} fits this cap eventually, because $\omega<\zeta$.
Finitely many exceptional lengths can be hardcoded.
All bottom gates use the split \eqref{eq:S23:live-split}.

The verifier first checks the complete syntax of the guess, in time polynomial in its encoding.
It checks that the local feature DAGs are acyclic, that the gate types are among the allowed Boolean ones, and that the wire and input indices are valid.
It checks that the local inputs are confined to their designated half, that the outer expression is a well-formed XOR of products across the two halves, and that there is one common prescribed split for every bottom circuit.
It checks that the threshold of the exact majority gate is an integer with $0\le u\le q$, where $q$ is the number of bottom inputs of the gate.
A threshold out of this range is rejected, or the circuit is first replaced by the canonical circuit for the constant zero.
Gates, wires, thresholds and input indices are all included in the guessed cap.
A malformed guess is rejected.
These checks do not require the proof of a semantic rank bound or the guess of a truth table.
In particular, a maliciously huge threshold in binary encoding cannot make the expansion of the square below exceed polynomial size.

Write the guessed circuit as
\[
U(x,i)=\Bigl[\,\sum_{j=1}^{q}C_j(x,i)=u\Bigr],\qquad C_j\in\mathcal{B},
\]
and form the function
\begin{equation}\label{eq:S23:square}
R(x,i)=\Bigl(\sum_{j}C_j(x,i)-u\Bigr)^{2},
\end{equation}
whose values are nonnegative integers.
By construction $R(x,i)=0$ when $U(x,i)=1$ and $R(x,i)\ge 1$ when $U(x,i)=0$.
Expanding the square,
\[
R=\sum_{j,j'}C_jC_{j'}-2u\sum_{j}C_j+u^{2},
\]
gives a signed sum of Boolean circuits in $\mathcal{B}$, using only \eqref{eq:S23:product} and the function that is one on all inputs.
Coefficients of magnitude greater than one may be realized by repeated signed terms, and the terms are still polynomially many.
Their number is $T=(q+u)^{2}\le 4q^{2}$, so $T=\poly(W(n))$.
We write $R=\sum_{t=1}^{T}\varepsilon_tB_t$ with signs $\varepsilon_t=\pm1$ and circuits $B_t\in\mathcal{B}$.
For every guess,
\begin{equation}\label{eq:S23:square-bound}
0\le R(x,i)\le T .
\end{equation}
The lower bound holds because $R$ is a square, and the upper bound because each $B_t$ takes the values $0$ and $1$.
When $U=\neg A_D$, the positivity of $R$ encodes the honest independent set: $R(x,i)>0$ if and only if the vertex $i$ belongs to the set constructed for $x$.
No unverified guess is assumed to be honest or nonnegative.
Nonnegativity follows algebraically from the square.

We say that $x$ selects the vertex $i$ when $R(x,i)>0$.
The verifier performs the following exact checks, in which $x$ ranges over $\{0,1\}^{n}$.
\begin{enumerate}[label=\arabic*.]
\item For every edge $\{i_1,i_2\}$ of the graph, test
\begin{equation}\label{eq:S23:edge-test}
\sum_{x}R(x,i_1)R(x,i_2)=0 .
\end{equation}
The left side expands into at most $T^{2}$ signed counts.
Each counted predicate is the AND of two circuits in $\mathcal{B}$ after a balanced restriction of the index.
Since all summands before the expansion are nonnegative, equality holds exactly when no assignment selects both endpoints.
\item For every condition $(\ell,b)$ of a vertex $i$, test
\begin{equation}\label{eq:S23:vertex-test}
\sum_{x}\bigl(\mathrm{ENC}_{\ell}(x)\oplus b\bigr)R(x,i)=0 .
\end{equation}
The encoding bit is a known parity, so each expanded count is again a count for a circuit in $\mathcal{B}$.
Nonnegativity makes the condition equivalent to the validity of the vertex restriction for every $x$: no $x$ selects a vertex that is forbidden for it.
\item After those checks pass, compute
\begin{equation}\label{eq:S23:total}
Z=\sum_{x}\sum_{i=1}^{v}R(x,i)
\end{equation}
by signed counts for circuits in $\mathcal{B}$, and accept if $Z\ge 2^{n}a$.
\end{enumerate}

The next lemma says that these checks are complete on unsatisfiable circuits and sound on circuits that accept almost everything.

\begin{lemma}\label{src:21.6:lem1}
Let $n$ be even, and let $D$ be a circuit on $n$ bits of size at most $2^{n^{\delta}}$.
\begin{enumerate}[label=(\roman*)]
\item If $D$ is unsatisfiable and the guess is a circuit that computes $\neg A_D$, then \eqref{eq:S23:edge-test} and \eqref{eq:S23:vertex-test} hold and $Z\ge 2^{n}a$.
\item If $n$ is sufficiently large and $D$ has acceptance density at least $1-1/G(n)$, then no guess is accepted.
\end{enumerate}
\end{lemma}

\begin{proof}
Completeness.
Let $D$ be unsatisfiable and $U=\neg A_D$.
Then $D(x)=0$ for every $x$, so each $x$ selects an allowed independent set of size $a$, namely the one constructed for $x$.
No $x$ selects both endpoints of an edge, so every summand of \eqref{eq:S23:edge-test} is zero.
No $x$ selects a vertex that is forbidden for it, so $\mathrm{ENC}_{\ell}(x)=b$ for every condition $(\ell,b)$ of a selected vertex, and every summand of \eqref{eq:S23:vertex-test} is zero.
Each selected pair contributes $R(x,i)\ge 1$ to \eqref{eq:S23:total}, and there are $a$ of them for each of the $2^{n}$ inputs, so $Z\ge 2^{n}a$.

Soundness.
Consider any guess that passes \eqref{eq:S23:edge-test} and \eqref{eq:S23:vertex-test}.
By the nonnegativity of $R$, the support $\{i : R(x,i)>0\}$ is an allowed independent set for each $x$.
If $D(x)=1$, the PCP guarantee of \cref{src:21.3:lem1} bounds its size by $a/2^{r_n}=a/H(n)$, and by \eqref{eq:S23:square-bound} the input $x$ contributes at most $Ta/H(n)$ to $Z$.
If $D(x)=0$, the support has at most $v$ elements and $x$ contributes at most $Tv$.
When $D$ has acceptance density at least $1-1/G(n)$, at most $2^{n}/G(n)$ inputs are of the second kind.
Hence
\begin{equation}\label{eq:S23:soundness}
Z\le 2^{n}\,\frac{Ta}{H(n)}+\frac{2^{n}}{G(n)}\,Tv .
\end{equation}
Now $\log T=O(n^{\zeta})$, $\log v=O(n^{\gamma})$ and $a\ge 1$, while $\log H(n)\ge n^{\gamma}$ and $\log G(n)\ge n^{\beta}$.
Since $\zeta<\gamma<\beta$, the right side is $o(2^{n}a)$.
It is strictly less than the acceptance threshold $2^{n}a$ for all sufficiently large $n$, where the bound on $n$ depends neither on $D$ nor on the guess.
Thus no guess accepts a circuit of this kind.
\end{proof}

It remains to bound the time and the sizes of the encodings.

\begin{lemma}\label{src:21.6:lem2}
For all sufficiently large even $n$ the algorithm runs in time
\begin{equation}\label{eq:S23:total-time}
2^{\,n-n^{1/4}+O(n^{\gamma})}=2^{\,n-\Omega(n^{1/4})} .
\end{equation}
\end{lemma}

\begin{proof}
All calls to the counting algorithm have exactly the original $n$ live assignment inputs, with the prescribed balanced split: in every counted circuit the index has been fixed, which removes $I_n/2$ positions from each half and leaves $x_L\mid x_R$.
The encoded size of a counted circuit is $\poly(W(n),n,I_n)=2^{O(n^{\zeta})}$, which is eventually below $2^{n^{1/4}}$.
So \cref{src:21.2:cor1} applies to every call.
There are at most $v^{2}$ edges with $T^{2}$ counts each, and $vT$ counts for $Z$.
The conditions number at most $2^{O(n^{\gamma})}$ in total, because the reduction runs within that time, and each of them needs $T$ counts.
The number of calls is therefore at most
\begin{equation}\label{eq:S23:calls}
\poly(v,T,n)=2^{O(n^{\gamma})} .
\end{equation}
The construction of the graph, the guess of the complete encoding of the witness, and the construction of all counted circuits fit within that same subexponential factor.
Each exact count has at most $n+1$ bits.
The signed sums and the threshold $2^{n}a$ have $n+O(n^{\gamma})$ bits, so the cost of their arithmetic is also absorbed.
By \eqref{eq:S23:count-time} the total time is \eqref{eq:S23:total-time}, and the equality there holds because $\gamma<1/4$.
\end{proof}

In particular the running time is below $2^{n}/G(n)^{c}$ for every constant $c$ once $n$ is large, because $\beta<1/4$.
No implicit enumeration over the enormous cube of padded inputs occurs.
The padding is used only to obtain a nonuniform witness circuit, and the final guessed encoding of that circuit is bounded by \eqref{eq:S23:guess-cap}.

\begin{proof}[Proof of \cref{src:21.4:prop1}]
Let $n$ be even and so large that \cref{src:21.5:lem2,src:21.6:lem1,src:21.6:lem2} apply and that the size bound \eqref{eq:S23:honest-size} is below $W(n)$.
Let $D$ be unsatisfiable.
The circuit $U_D$ of \cref{src:21.5:lem2} computes $\neg A_D$ and has encoded size at most $W(n)$.
If its threshold is out of range it computes the constant zero, and we replace it by the canonical circuit for that constant.
So some computation guesses a circuit for $\neg A_D$ that passes the syntax check, and by \cref{src:21.6:lem1} this computation accepts.
Let now $D$ have acceptance density at least $1-1/G(n)$.
By the same lemma no computation accepts.
The running time is given by \cref{src:21.6:lem2}, and $\sigma=1/4$.
\end{proof}

\subsection{Gap amplification and the end of the proof}
\label{sec:src:21.7}

\Cref{src:21.4:prop1} needs the promise that a satisfiable circuit accepts almost all of its inputs, and it is proved at even lengths only.
The hierarchy theorem, \cref{src:21.3:thm1}, asks for the promise with gap one half.
The deterministic list of \cref{src:21.3:lem2} converts the second promise into the first, at the cost of a slightly longer input, and the extra length is small compared with the saving of the counting algorithm.

\begin{proposition}\label{src:21.7:prop1}
Assume that \eqref{eq:S23:main} fails for $k$, and let $\eta=\delta/2>0$.
There is a nondeterministic algorithm with the following properties for all sufficiently large $m$.
Its input is an unrestricted circuit $C$ on $m$ bits of size at most $2^{m^{\eta}}$.
It runs in time $2^{m-m^{\eta}}$.
If $C$ is unsatisfiable, some computation accepts, and if $C$ has acceptance density at least one half, no computation accepts.
\end{proposition}

\begin{proof}
Take an unrestricted circuit $C$ on $m$ bits of size at most $2^{m^{\eta}}$, promised to be either unsatisfiable or of acceptance density at least one half.
Choose
\begin{equation}\label{eq:S23:sampler-length}
N=m+O(m^{\beta})
\end{equation}
large enough for the seed of the published list of \cref{src:21.3:lem2} with failure parameter $G(N)=2^{\lceil N^{\beta}\rceil}$.
More explicitly, let the list need a seed of $m+\psi\lceil N^{\beta}\rceil$ bits, with a constant $\psi$.
Take $N$ to be the least even integer that is at least $m+\lceil Km^{\beta}\rceil$, with a sufficiently large fixed $K$, and pad any unused seed positions.
For large $m$ we have $N\le 2m$, hence $\lceil N^{\beta}\rceil\le 2^{\beta}m^{\beta}+1$, so any $K>2^{\beta}(\psi+2)$ suffices.
The new circuit $D$ reads $N$ bits and outputs the OR of the evaluations of $C$ on the list of the deterministic sampler.
This covers every original length $m$, while the algorithm of \cref{src:21.4:prop1} is used only at its proved even lengths.

Unsatisfiability is preserved, and a circuit $C$ of acceptance density at least one half gives a circuit $D$ of acceptance density at least $1-1/G(N)$.
The new encoded circuit has size
\begin{equation}\label{eq:S23:new-size}
\poly(m,N^{\beta})\,2^{m^{\eta}}\le 2^{N^{\delta}}
\end{equation}
eventually, because $\eta<\delta$.
Apply the nondeterministic algorithm of \cref{src:21.4:prop1} to $D$.
Its time is
\begin{equation}\label{eq:S23:final-time}
2^{\,N-\Omega(N^{1/4})}=2^{\,m+O(m^{\beta})-\Omega(m^{1/4})}\le 2^{\,m-m^{\eta}}
\end{equation}
for all sufficiently large $m$, since $\beta<1/4$ and $\eta<1/4$.
The construction of the circuit $D$ takes less time.
Finitely many exceptional lengths are absorbed by a constant factor in the time bound, or by reducing $\eta$ once more.
\end{proof}

\begin{proof}[Proof of the first assertion of \cref{src:21:thm1}]
Suppose that \eqref{eq:S23:main} fails for $k$.
The algorithm of \cref{src:21.7:prop1} is the nondeterministic algorithm for GAP-UNSAT that the imported hierarchy theorem, \cref{src:21.3:thm1}, requires as its premise.
For each fixed quasi-polynomial cap for ordinary circuits, that theorem supplies a language in $\QuasiNP$ outside that cap.
But the assumption places all languages of $\QuasiNP$ within one fixed cap for $\mathcal{H}$-circuits.
Every such circuit has an ordinary Boolean simulation with polynomial overhead: sum the output bits of its bottom circuits and compare the sum with the encoded threshold.
The resulting bound for ordinary circuits is contained in a fixed quasi-polynomial cap; for instance it is below $n^{(\log n)^{k+1}}$ for large $n$.
Choose the conclusion of the hierarchy theorem for that cap to obtain a contradiction.
This proves \eqref{eq:S23:main}.
\end{proof}

\subsection{Sparse symmetric output gates}
\label{sec:src:21.8}

It remains to pass from exact majority gates to symmetric gates that accept a bounded number of Hamming weights.
Such a gate tests whether a count lies in a small set, which is the vanishing of a polynomial of bounded degree in the count.
After expansion, this polynomial is an integer combination of conjunctions of a bounded number of the inputs, and its vanishing can be tested by one exact majority gate.
Conjunctions of circuits in $\mathcal{B}$ on a common split are again in $\mathcal{B}$.

\begin{lemma}\label{src:21.8:lem1}
Let a top symmetric gate accept exactly the count values $a_1,\dots,a_s$, with fixed $s=O(1)$, on Boolean bottom outputs $Y_1,\dots,Y_q$.
Then it is equal to an exact majority gate, with an integer threshold, on $q^{O(s)}$ Boolean terms.
Each term is an AND of at most $s$ of the $Y_i$, or the negation of such an AND.
If the $Y_i$ are computed by circuits in $\mathcal{B}$ on a common split, each term is computed by a circuit in $\mathcal{B}$ on the same split, and the conversion costs a fixed polynomial in the original encoded size.
\end{lemma}

\begin{proof}
The gate accepts exactly when
\begin{equation}\label{eq:S23:sparse-zero}
\prod_{j=1}^{s}\Bigl(\sum_{i=1}^{q}Y_i-a_j\Bigr)=0 .
\end{equation}
Expand the product and make it multilinear with the relations $Y_i^{2}=Y_i$.
The result is an integer combination of monomials, each a product of at most $s$ distinct variables.
There are $q^{O(s)}$ terms, and the coefficients have magnitude at most $q^{O(s)}$; here the count values $a_j$ are taken between $0$ and $q$, since a value outside this range is never attained and can be discarded.
A monomial $M$ is an AND of constant fan-in.
Each positive term is a number of repeated copies of such an AND.
Each negative term $-bM$, with $b>0$, is rewritten as $b(1-M)-b$, where $1-M$ is the corresponding OR of negated inputs.
After this rewriting the left side of \eqref{eq:S23:sparse-zero} is the number of ones among all the copies, minus the sum of the constants $b$.
Thus the zero test is an exact majority gate on $q^{O(s)}$ Boolean terms, with an integer threshold, and all added constants are charged.
Each term compiles into $\mathcal{B}$ by the closure under AND and NOT of \cref{src:21.2:lem1}, applied a constant number of times on the same split.
The total size is a fixed polynomial in the original encoded size.
\end{proof}

\begin{proof}[Proof of the second assertion of \cref{src:21:thm1}]
The conversion of \cref{src:21.8:lem1} is the standard one from sparse symmetric gates to exact majority gates, and it is also given in \cite[Theorem 10]{VW23}.
It costs a fixed polynomial in the original encoded size, say with exponent $C$.
In particular, a cap $n^{(\log n)^{k}}$ becomes at most $n^{C(\log n)^{k}}$, which is below $n^{(\log n)^{k+1}}$ eventually.
This polynomial blowup must not be absorbed into the multiplicative constant of the original cap.
We invoke instead the theorem already proved for exact majority gates, at the cap $k+1$.
Let $L$ be a language in $\QuasiNP$ outside $\SIZE_{\EMAJ\circ\mathcal{B}}\bigl(O(n^{(\log n)^{k+1}})\bigr)$.
Suppose that $L$ had circuits of size $O(n^{(\log n)^{k}})$ with output gates from a fixed family with a fixed sparsity bound, over $\mathcal{B}$.
The conversion would give $L$ circuits in $\EMAJ\circ\mathcal{B}$ of size at most $n^{(\log n)^{k+1}}$ at all large lengths, which is excluded.
The language that is hard for exact majority gates at that higher cap works simultaneously for every fixed sparsity bound and every family of output gates, since each conversion has some fixed exponent $C$.
This proves the stated extension.
\end{proof}

The smallest case already gives one language that serves all polynomial bounds.

\begin{corollary}\label{src:21.8:cor1}
A language in $\QuasiNP$ that is hard for $\EMAJ\circ\mathcal{B}$ at the cap $k=1$ lies outside every polynomial cap, for every family of output gates of fixed sparsity in this restricted model.
\end{corollary}

\begin{proof}
A circuit of polynomial size with an output gate of fixed sparsity converts, by \cref{src:21.8:lem1}, into a circuit in $\EMAJ\circ\mathcal{B}$ of polynomial size.
Every polynomial is below $n^{\log n}$ eventually, and the language has no circuits in $\EMAJ\circ\mathcal{B}$ of size $O(n^{\log n})$.
\end{proof}

This corollary still does not supply one language outside all quasi-polynomial caps.

\subsection{Scope of the argument}
\label{sec:src:21.9}

The proof combines published ingredients with a new encoding, and its algorithm exists only under a hypothesis that the theorem refutes.
We state what the argument uses and what it does not establish.

\begin{remark}\label{src:21.9:rem1}
A literal application of the published theorem of \cite{VW23}, using only the closure of $\mathcal{B}$ under AND, NOT and parities, would leave the convention of a fixed split unchecked.
\Cref{sec:src:21.4,sec:src:21.5,sec:src:21.6,sec:src:21.7} supply a complete replacement for the step in which inputs are restricted and padded, with the full description of the input circuit included in one uniform language.

The algorithm constructed in the proof does not solve the satisfiability problem for unrestricted circuits unconditionally.
The proof constructs a generic algorithm for GAP-UNSAT under the hypothesis, made for contradiction, that every language in $\QuasiNP$ has small circuits of the stated restricted form.
It then invokes the standard hierarchy theorem to refute that hypothesis.
The existence of the nonuniform witness circuit is the place where the hypothesis is used.

The proof depends on the counting algorithm of \cref{src:6.2}, on the elementary closure properties of \cref{src:21.2:lem1}, and on the three published results of \cref{sec:src:21.3}.
It does not depend on the integer identity tests of \cref{src:5.9,src:5.11}, on the algorithms over finite fields, on the normalization of rational coefficients, or on any unverified conjecture about the tails of a common family of polynomials.
No claim of priority is made for the underlying architecture of \cite{VW23} or for the conversion of sparse symmetric gates.

The inequalities between the exponents for representative caps, the balanced deletion of control and index positions, and the verification identities for sums of nonnegative terms have also been checked by computer, exhaustively on small examples.
These checks do not execute a PCP construction and do not prove a time hierarchy.
The universal proof is the argument above, with the three external results.
No formal verification of it by a proof assistant is claimed.
\end{remark}

\subsection{The unrestricted implication over a fixed finite field and its missing premise}
\label{sec:src:21.10}

The lower bound of this section is for a restricted class of Boolean circuits.
We end by stating what the corresponding implication for unrestricted circuits requires over a fixed finite field, and why the algorithms of this paper do not supply it.

That implication is an important motivation for the problem of mixed-cut zero testing of \cref{src:10.1}.
In that problem a tensor over a fixed prime field is given as a sum of products of explicit factor tables, where each product may group the indices in its own way, and one has to decide whether the tensor is zero.
The cost asked for in \cref{src:10.1} has the same shape as the time bound in the premise that we now describe.

The implication from algorithms to lower bounds is due to Chukhin, Gajulapalli, Golovnev and Mihajlin \cite{CGGM26}.
In their Theorem 3 and Corollary 4 the relevant premise is an algorithm that accepts the circuits computing the zero polynomial.
The circuits are ordinary circuits over one fixed finite field that compute polynomials of degree at most $d$, and their intermediate degrees are arbitrary.
For encoding size $s$ and number of variables $t$, the algorithm has to run in time $s^{a(d)}t^{b(d)}$.
The exponents must satisfy
\[
a(d)=o(d)\qquad\text{and}\qquad b(d)\le(1-\varepsilon)d
\]
for a fixed positive $\varepsilon$, at infinitely many fixed degrees $d$.
The conclusion is the disjunction
\[
\NE\not\subseteq\SIZE[2^{n}/(2n)]\qquad\text{or}\qquad \VP_{\F_p}\neq\VNP_{\F_p}.
\]
No choice of branch is implied.

The status of this disjunction changed while this paper was being written.
Two manuscripts announced proofs that $\VP\neq\VNP$ over every field \cite{ClaudeVP26,OpenAIVP26}.
If these proofs stand, the second branch holds outright, for a reason that has nothing to do with identity testing, and the disjunction gives no information on $\NE$.
The premise keeps its interest as an algorithmic problem, and we state what is missing for it with this understanding.
Alternatives whose arithmetic branch is stronger than a separation, such as \cref{src:19.2}, are not affected.

The algorithms of this paper do not meet this premise in full.
The relevant ones are the algorithm for fixed scope of \cref{sec:src:8}, the algorithm for sparse results of \cref{sec:src:11.1}, the algorithm for bounded activity depth of \cref{sec:src:11.3}, the algorithm for a common margin of \cref{sec:src:10.4}, and the fragmentation algorithms of \cref{sec:src:10.7}.
None of them meets the full premise on the arbitrary decompositions that the balanced frontier construction of \cref{src:5.5,src:5.6} produces from a circuit.
The algorithm with reusable probes of \cref{sec:src:10.1} is uniform, but it has a preprocessing term that is exponential, and this term cannot be erased when the number of terms is arbitrary.
Moreover, when a result about coefficient arrays is applied to circuits of bounded degree in the ordinary semantic sense, any syntactic typing or polarization that is needed must be charged.

A formulation of the transfer in terms of coherent proofs, which is developed in \cref{sec:app:PL}, separates the existence of an honest witness from its verification.
Assume that the same fixed $\VNP$ family of \cite{CGGM26}, the universal family of \cref{src:19.4}, has small circuits.
Under this assumption the formulation constructs economical coherent linear links, tables of mask prefixes in one extended independent basis, and data on dyadic supports off the diagonal.
These objects are constructed in \cref{app:PL:thm7,app:PL:thm8,app:PL:thm9} and are not used elsewhere in this paper.
The literal residual identities, linked to their sources, must nevertheless be verified.
Here the requirement on the checker matters.
If a proposed literal checker is to be complete on every chosen honest representation, it already captures pure set-multilinear identity testing: one attaches private marker tags to the terms (\cref{app:PL:thm10}).
An existential choice of one good honest trace is a weaker requirement, and one that may be achievable.

The statement that this line of work leads to is a theorem on the proof resources of packed branching programs, which is stated and proved in \cref{app:PL:coherent}.
Its proof follows the packed route of \cref{src:19.3:rem1}, and not the coherent data above, which give no packed proofs; \cref{app:PL:rem2} compares the two routes.

\begin{remark}\label{src:21.10:rem1}
The theorem on proof resources for packed branching programs has the following parameters: the coefficient field $\F_2$, native degree $72$, size exponent $2$ for the family, and the caps on auxiliary annotations stated with it.
\Cref{sec:src:19.3} discusses the same endpoint.
The theorem asserts that at least one of three branches holds:
\begin{enumerate}[label=(\roman*)]
\item a circuit lower bound for $\NE$ that is close to the maximal circuit size;
\item a lower bound on the ordinary circuit size of the same fixed $\VNP$ family;
\item the failure of the budget for honest proofs, infinitely often.
\end{enumerate}
Equivalently, it is conditional: if the budget for honest proofs fails only finitely often, then one of the branches (i) and (ii) holds.
It is not the unconditional separation over the field with two branches, as in the disjunction displayed above.
\end{remark}

For this reason we do not promote the conditional transfer of traces, or any hypothesis on integer identity testing, into an unconditional result over a finite field.
The proofs, the quantitative account of the resources and the corrections of scope accompany the manuscript.
Several distinctions must remain in place: between lower bounds for $\NEXP$ and for $\NE$, between exact and approximate hardness, between nonuniform advice and uniform algorithms, and between restricted and arbitrary classes of Boolean circuits.

\part*{Conclusion and appendices}\addcontentsline{toc}{part}{Conclusion and appendices}
\section{Concluding remarks}\label{sec:src:22}

The results of Part~I show that restriction of tensors over a ring carries information that is lost both at the generic fiber and at the special fiber. Purity is a sufficient condition for descent, and it descends relative costs as well as ranks. The spectrum then supplies arithmetic invariants for comparing two tensors. Bounded saturation and the removal of denominators of sublinear exponent deal with a different obstruction. They turn smoothability of the geometric fibers into bounds on the asymptotic rank over the ring. The theorems for small length, for two generators and for radical filtrations are cases in which this obstruction can be controlled completely. The phase theorem for full squares extends the universal smoothability bands to every embedding dimension at least five, in characteristic zero, at every prime through $89$, and at all but finitely many other characteristics. The complementary result, that a generic algebra in the intermediate range is not smoothable, is an obstruction to ordinary border rank only. The corresponding asymptotic question is not settled by a parameter count.

The algorithms of Parts~II and~III carry out explicit operations on coefficients without treating an exponentially large coefficient table as a free input. Over the integers, positivity supports exact verification by moments of small fixed order. In finite characteristic the algorithms use pivot identities, relations between modular states, carry circuits, and representations with bounded overlap instead. The cube problem with three cuts is solved over every field, with an overhead that is polynomial in the number of terms, at the exponent of the input tables. Several independent regimes of growing degree achieve both a fixed saving in the exponent of the alphabet and an exponent in the number of terms that is sublinear in the degree. The compilers for bounded overlap return the complete canonical residue and the exact integer quotient without factoring the modulus. Their promise concerns the residues of the products that occur, and it does not require the absence of local zero divisors. The arguments based on binary diameter and on covers by two blocks extend the method through five, six and seven simultaneous products, and they exhibit a limit of that tripartite geometry at seven half scopes. None of this shows that an arbitrary circuit admits the favorable representations that the algorithms need. Counting on the original Boolean inputs is another instance of the same accounting of resources.

Two unresolved issues should be kept apart from the results proved here. Firstly, the general comparison problem in mixed characteristic is not reduced to checking two field ranks, as the example of the weighted diagonals in \cref{src:2.12} shows. Secondly, the algorithms over finite fields do not supply the unrestricted uniform mixed-cut test with the exponent in the number of terms that growing degree requires. A nonuniform family of probes is not a uniform generator. The disjunction that this test was meant to yield, between a nearly maximal Boolean lower bound and the separation of $\VP$ from $\VNP$ over a fixed field, has since been decided by its arithmetic branch if the announced proofs \cite{ClaudeVP26,OpenAIVP26} stand, as explained in \cref{sec:src:21.10}. The test itself remains open as an algorithmic problem. Our quantitative results on integer contraction rely on the imported network theorems that are named where they are used. The elementary constructions for moments and for carries do not. No conclusion in this paper uses a separation of $\VP$ and $\VNP$.

\paragraph{Proof development and reproducibility.} The research program used AI reasoning systems in developing and checking mathematical arguments under the author's direction. This article presents selected arguments, with their hypotheses and actual proof bodies. The finite rank-eight and rank-ten tangent certificates are checked by exact integer arithmetic, not sampling characteristics; the complete downset enumeration is deterministic. Accompanying scripts give both the original calculation and a separate reconstruction of the matrices and all 18 selected integer minors. We replayed these calculations and the finite diagnostic suites for coefficient contraction, Boolean counting and repair, tagged moment examples, and scalar modular carries. They passed. These checks do not establish the imported asymptotic algorithms, settle priority, or constitute a full independent mathematical or Lean audit. Further external scrutiny is invited.
\appendix
\section{Smoothability of algebras of length at most seven}\label{sec:src:A}
This appendix proves the statement about fields that \cref{src:4.3} needs for ranks up to seven.
Over an algebraically closed field, every finite commutative algebra of length at most seven is smoothable.
The statement is needed in every characteristic, including two and three, so the proof below avoids every division by an integer.

We recall the terms from \cref{sec:src:4.1}.
Let $K$ be an algebraically closed field.
A law of length $n$ is a commutative and associative multiplication on $K^n$ for which the first basis vector $e_0$ is the unit.
The laws are the $K$-points of the scheme $\mathcal{H}_n$, and the structure constants are its coordinates.
A law is split if its algebra is isomorphic to $K^n$ with coordinatewise multiplication, and $S_n(K)\subset\mathcal{H}_n(K)$ is the Zariski closure of the set of split laws.
An algebra of length $n$ is smoothable if its law, written in a basis whose first element is the unit, lies in $S_n(K)$.
This does not depend on the basis.

The proof has two ingredients.
A local algebra whose radical is generated by at most two elements is a quotient of the polynomial ring in two variables.
For such quotients we import Fogarty's theorem on the Hilbert scheme of points in the plane, which holds in every characteristic.
The other local algebras of length at most seven have a radical with very few nonzero products, and for them we write down deformations by hand.
Almost all of these deformations follow one pattern.
We look for generators of the radical that are orthogonal to each other, that kill the rest of the radical, and whose squares lie in the socle, the set of elements that the radical multiplies to zero.
A small change of their squares turns such generators into multiples of idempotents.
Each idempotent splits off a factor $K$, and what remains is a shorter algebra that is already known to be smoothable.
Finding such generators means diagonalizing one or two symmetric bilinear forms.
This is not always possible, for instance for a nonzero alternating form in characteristic two.
So we diagonalize only the forms in a dense open set, and use that smoothability is a closed condition.

All arguments in this appendix work over one field at a time.
They do not produce a smoothing over $\Z$.
The passage from fields to the integers is the subject of \cref{sec:src:4} and of \cref{sec:src:B}.

\subsection{Smoothings of laws and of ideals}

Fogarty's theorem is about ideals of a polynomial ring, while smoothability was defined through structure constants.
This subsection compares the two points of view, states the theorem together with its consequence for radicals with at most two generators, and collects two elementary facts about smoothable laws that the main proof uses many times.

Let $I\subset K[x_1,\dots,x_e]$ be an ideal whose quotient has length $n$.
Such ideals are the $K$-points of the Hilbert scheme of $n$ points of affine $e$-space.
Among them are the ideals of $n$ distinct points of $K^e$, whose quotients are isomorphic to $K^n$.
We say that the quotient $K[x_1,\dots,x_e]/I$ has an embedded smoothing if $I$ lies in the Zariski closure of the set of ideals of $n$ distinct points.
The next lemma says that this notion agrees with smoothability of the law, once a set of generators is fixed.

\begin{lemma}\label{src:A:lem1}
Let $K$ be an algebraically closed field.
\begin{enumerate}[label=(\roman*)]
\item If a quotient $K[x_1,\dots,x_e]/I$ of length $n$ has an embedded smoothing, then it is smoothable.
\item Conversely, let an algebra of length $n$ be smoothable, and let $g_1,\dots,g_e$ generate it.
Then its presentation $K[x_1,\dots,x_e]/I$, in which $x_i$ maps to $g_i$, has an embedded smoothing.
\end{enumerate}
\end{lemma}

\begin{proof}
(i) Choose monomials $m_1=1,m_2,\dots,m_n$ whose classes form a basis of $K[x_1,\dots,x_e]/I$.
Let $U$ be the set of ideals $J$ of the Hilbert scheme for which the classes of $m_1,\dots,m_n$ form a basis of the quotient by $J$.
This is an open subset that contains $I$.
On $U$ the universal quotient is free with basis $m_1,\dots,m_n$, so its structure constants in this basis are regular functions on $U$.
They define a morphism from $U$ to $\mathcal{H}_n$ over $K$, which sends an ideal of $n$ distinct points to a split law.
Since $U$ is open and $I$ lies in the closure of the ideals of $n$ distinct points, $I$ also lies in the closure of those among them that belong to $U$.
By continuity, the law of $K[x_1,\dots,x_e]/I$ in the basis $m_1,\dots,m_n$ lies in $S_n(K)$.

(ii) Let $\lambda_0\in S_n(K)$ be the law of the algebra in a basis whose first element is the unit, and regard $g_1,\dots,g_e$ as vectors of $K^n$.
Choose monomials $m_1=1,m_2,\dots,m_n$ whose values at $(g_1,\dots,g_e)$ form a basis of the algebra, and let $U$ be the open set of the Hilbert scheme attached to these monomials as in (i).
For an arbitrary law $\lambda$, evaluate the same monomials at $(g_1,\dots,g_e)$ with the multiplication $\lambda$.
This gives $n$ vectors of $K^n$ whose coordinates are polynomials in the structure constants of $\lambda$.
Let $\Delta(\lambda)$ be their determinant.
Then $\Delta(\lambda_0)\neq 0$.
On the open set of $\mathcal{H}_n(K)$ where $\Delta\neq 0$, the homomorphism from $K[x_1,\dots,x_e]$ to the algebra of $\lambda$ that sends $x_i$ to $g_i$ is surjective, and the classes of $m_1,\dots,m_n$ form a basis of the quotient by its kernel $I_\lambda$.
These quotients form a flat family of length $n$ over that open set, so $\lambda\mapsto I_\lambda$ is a morphism from it to $U$.
The morphism sends $\lambda_0$ to $I$.
It sends a split law to the kernel of a surjection from $K[x_1,\dots,x_e]$ onto $K^n$, which is the ideal of $n$ distinct points.
As in (i), $\lambda_0$ lies in the closure of the split laws with $\Delta\neq 0$, and therefore $I$ lies in the closure of the ideals of $n$ distinct points.
\end{proof}

The theorem we import describes the Hilbert scheme of points of the plane.
It is stated over a field and over the integers; the relative form is used in the proof of \cref{src:4.4}.

\begin{theorem}[{\cite[Proposition 2.3, Theorems 2.4 and 2.9, Corollary 2.10]{Fog68}}]\label{src:A.1}
\leavevmode
\begin{enumerate}[label=(\roman*)]
\item For the projective plane over an algebraically closed field of any characteristic, the Hilbert scheme of subschemes of length $n$ is smooth and irreducible of dimension $2n$, and the locus of $n$ distinct reduced points is dense in it.
\item The relative Hilbert scheme of subschemes of length $n$ of $\PP^2_{\Z}$ is smooth over $\Z$.
\item The corresponding open subschemes that parameterize subschemes of the affine plane, and those on which a fixed set of monomials is a basis of the quotient, inherit these properties.
\end{enumerate}
\end{theorem}

For a local algebra with radical $\mathfrak{m}$, the number $e=\dim_K\mathfrak{m}/\mathfrak{m}^2$ is its embedding dimension.
It is the least number of generators of the radical.
The theorem settles all local algebras for which this number is at most two.

\begin{corollary}\label{src:A:cor1}
Over an algebraically closed field of any characteristic, every local finite algebra of embedding dimension at most two is smoothable.
\end{corollary}

\begin{proof}
Let $\mathfrak{m}$ be the radical, and let $g_1,g_2\in\mathfrak{m}$ span $\mathfrak{m}/\mathfrak{m}^2$.
The radical is nilpotent.
By induction on $k$, the monomials of degree $k$ in $g_1,g_2$ span $\mathfrak{m}^k$ modulo $\mathfrak{m}^{k+1}$, and $\mathfrak{m}^k=0$ for large $k$.
Since the residue field is $K$, the elements $g_1,g_2$ generate the algebra, which is therefore a quotient of $K[x_1,x_2]$ of finite length $n$.
By \cref{src:A.1}, the Hilbert scheme of $n$ points of the affine plane is irreducible and the ideals of $n$ distinct points are dense in it.
So the quotient has an embedded smoothing, and \cref{src:A:lem1} shows that the algebra is smoothable.

For embedding dimension one there is also a direct argument.
The algebra is $K[x]/(x^n)$.
Choose distinct elements $c_1,\dots,c_n$ of $K$ and put $f_t=\prod_{i}(x-tc_i)$ for $t\in K$.
The algebra $K[x]/(f_t)$ has the basis $1,x,\dots,x^{n-1}$, and its structure constants are polynomials in $t$.
For $t\neq 0$ the polynomial $f_t$ has distinct roots, so the algebra is split.
At $t=0$ it is $K[x]/(x^n)$.
Since $S_n(K)$ is closed, the law at $t=0$ lies in it.
\end{proof}

Two elementary facts are used throughout the proof of the main theorem.
Firstly, products of smoothable algebras are smoothable, so the local factors of an algebra can be treated one at a time.
Secondly, to prove that a law is smoothable we may place it in a family with one parameter and look only at the generic member of the family.

\begin{lemma}\label{src:A:lem2}
Let $K$ be an algebraically closed field.
\begin{enumerate}[label=(\roman*)]
\item A product of finitely many smoothable $K$-algebras is smoothable.
\item Let $\lambda(t)$ be a law of length $n$ whose structure constants are polynomials in one variable $t$ with coefficients in $K$, and let $\Omega$ be an algebraic closure of the function field $K(t)$.
If $\lambda(t)$, regarded as a law over $\Omega$, is smoothable, then $\lambda(t_0)$ is smoothable for every $t_0\in K$.
\end{enumerate}
\end{lemma}

\begin{proof}
(i) It is enough to treat two factors.
Let the first algebra have the basis $f_0,f_1,\dots,f_{n_1-1}$ with unit $f_0$ and law $\lambda_1$, and the second the basis $f'_0,f'_1,\dots,f'_{n_2-1}$ with unit $f'_0$ and law $\lambda_2$.
In the product algebra we use the basis
\[
(f_0,f'_0),\ (f_1,0),\ \dots,\ (f_{n_1-1},0),\ (0,f'_0),\ (0,f'_1),\ \dots,\ (0,f'_{n_2-1}),
\]
whose first element is the unit.
It is obtained from the union of the two bases by one fixed invertible matrix.
The structure constants of the product in this basis are polynomials in the structure constants of $\lambda_1$ and $\lambda_2$.
This defines a polynomial map
\[
\mathcal{H}_{n_1}(K)\times\mathcal{H}_{n_2}(K)\longrightarrow\mathcal{H}_{n_1+n_2}(K),
\]
which sends a pair of split laws to a split law.
The pairs of split laws are dense in $S_{n_1}(K)\times S_{n_2}(K)$, because a product of dense subsets is dense in the product.
By continuity the map sends $S_{n_1}(K)\times S_{n_2}(K)$ into $S_{n_1+n_2}(K)$.

(ii) Recall from \cref{sec:src:4.1} the homomorphism $H_n\to P_n$ that describes split laws.
Here $P_n$ is the coordinate ring of the invertible matrices $M$ with first column all one, and the homomorphism transports coordinatewise multiplication by $M$.
Over an algebraically closed field every split law arises from some $M$.
So $S_n(K)$ is the zero set of the kernel $J$ of $H_n\otimes K\to P_n\otimes K$.
The field extension $K\subset\Omega$ is flat, so the kernel of $H_n\otimes\Omega\to P_n\otimes\Omega$ is $J\otimes_K\Omega$, and $S_n(\Omega)$ is the zero set of the same polynomials.
Let $f\in J$.
If $\lambda(t)$ lies in $S_n(\Omega)$, then $f(\lambda(t))=0$ in $\Omega$.
But $f(\lambda(t))$ is a polynomial in $t$ with coefficients in $K$, so it is the zero polynomial, and $f(\lambda(t_0))=0$ for every $t_0\in K$.
This holds for all $f\in J$, so $\lambda(t_0)\in S_n(K)$.
\end{proof}

Both parts of \cref{src:A:lem2} concern one field at a time.
They do not choose a smoothing over the integers.

\subsection{The theorem for length at most seven}

With these tools we can state and prove the result of this appendix.
The statement uses the following invariant.
For a local algebra with radical $\mathfrak{m}$, its radical Hilbert function is the sequence of dimensions
\[
h_k=\dim_K \mathfrak{m}^k/\mathfrak{m}^{k+1},\qquad k\ge 0,
\]
written as a tuple with trailing zeros omitted.
Thus $h_0=1$, the entry $h_1$ is the embedding dimension $e$, and the entries add up to the length.
For example $K[x]/(x^4)$ has the function $(1,1,1,1)$, and the function $(1,e)$ means that $\mathfrak{m}^2=0$.

The theorem covers every algebra of length at most seven, and in addition one family of local algebras of arbitrary length.
The second part is used in \cref{sec:src:B}, where the function $(1,5,2,1)$ occurs at length nine.

\begin{theorem}\label{src:A.2}
Every finite commutative associative unital algebra of length at most seven over an algebraically closed field is smoothable, in every characteristic.
Moreover, every local algebra with radical Hilbert function $(1,e,2,1)$ is smoothable, for any embedding dimension $e$ for which this function occurs.
\end{theorem}

The proof goes through the local algebras according to the size of their radical.
Write $\mathfrak{m}$ for the radical, $e$ for the embedding dimension and $h=\dim\mathfrak{m}^2$.
When $e\le 2$ the surface theorem applies.
When $e\ge 3$ and the length is at most seven we have $h\le 3$, which leaves a short list of shapes for the multiplication on $\mathfrak{m}$.
In all but one of them we find generators that can be split off by the deformation described in the opening of this appendix, and we are left with an algebra of smaller length.
The exception is the Hilbert function $(1,3,3)$.
There we obtain the algebra as a limit of the algebras of functions on seven points of $K^3$ that move to the origin.

\begin{proof}
A finite $K$-algebra is a product of local algebras, and each local factor has residue field $K$ because $K$ is algebraically closed.
By \cref{src:A:lem2}, it suffices to prove that every local algebra of length $n\le 7$ is smoothable, together with the assertion about the function $(1,e,2,1)$.
Fix a local algebra with radical $\mathfrak{m}$, and put $e=\dim\mathfrak{m}/\mathfrak{m}^2$ and $h=\dim\mathfrak{m}^2$.
We have
\[
n=1+e+h.
\]
If $e\le 2$ the algebra is smoothable by \cref{src:A:cor1}.
So we assume $e\ge 3$.
If in addition $n\le 7$, then $h\le 3$.
We prove the cases below, including the function $(1,e,2,1)$ for arbitrary $e$, and check at the end that they exhaust all lengths up to seven.

We use the following consequence of the fact that $S_n(K)$ is closed, and call it the closedness argument.
Let $P$ be an affine space over $K$ with a map $P\to\mathcal{H}_n(K)$ given by polynomials.
The inverse image of $S_n(K)$ is closed in $P$.
So if the laws attached to the points of a dense subset of $P$ are smoothable, then the laws attached to all points of $P$ are smoothable.

\paragraph{Radical of square zero.}
Suppose $h=0$, and let $x_1,\dots,x_e$ be a basis of $\mathfrak{m}$, so that $x_ix_j=0$ for all $i,j$.
For $\epsilon\in K$ we change the multiplication on the same basis $1,x_1,\dots,x_e$ to
\[
x_i^2=\epsilon x_i,\qquad x_ix_j=0\quad(i\neq j).
\]
This is associative.
Indeed a product of three of the $x_i$ vanishes, in every bracketing, unless the three are equal, and for three equal factors associativity follows from commutativity.
For nonzero $\epsilon$ the elements $u_i=x_i/\epsilon$ satisfy $u_i^2=u_i$ and $u_iu_j=0$ for $i\neq j$.
Together with the complementary idempotent $1-\sum_iu_i$ they form a basis of $e+1$ orthogonal idempotents, so the law is split.
The structure constants are polynomials in $\epsilon$, and at $\epsilon=0$ we recover the original law.
By the closedness argument on the line with coordinate $\epsilon$, the original algebra is smoothable.

\paragraph{A deformation that splits off generators.}
The same idea works when the squares of the chosen generators are not zero, as long as they lie in the socle.
Suppose that $\mathfrak{m}$ has a basis $x_1,\dots,x_k,z_1,\dots,z_l$ with the following properties, where $Z$ denotes the span of $z_1,\dots,z_l$.
\begin{enumerate}[label=(\alph*)]
\item The space $Z$ contains $\mathfrak{m}^2$.
\item We have $x_ix_j=0$ for $i\neq j$, and $x_iz_j=0$ for all $i$ and $j$.
\item Each square $w_i=x_i^2$ annihilates $\mathfrak{m}$.
\end{enumerate}
By (a) the space $Z$ is closed under multiplication, so $K\oplus Z$ is a local subalgebra with radical $Z$.
We claim that if the algebra $K\oplus Z$ is smoothable, then so is the given algebra.

For $\epsilon\in K$ we change the squares of the $x_i$ to
\[
x_i^2=w_i+\epsilon x_i
\]
and keep all other products of basis elements.
We check associativity on triples of basis elements of $\mathfrak{m}$.
Since the multiplication is commutative, it is enough to see that for each triple the product does not depend on which two factors are multiplied first.
For three elements of $Z$ nothing has changed.
A product of $x_i$ with two elements of $Z$ is zero, because $Z$ is closed under multiplication and $x_i$ kills $Z$.
For $x_i,x_i,z$ with $z\in Z$ we get $(x_ix_i)z=w_iz+\epsilon x_iz=0$ and $x_i(x_iz)=0$, because $w_i$ annihilates the radical.
For $x_i,x_j,z$ with $i\neq j$ every product is zero.
For $x_i,x_i,x_j$ with $i\neq j$ we get $(x_ix_i)x_j=w_ix_j+\epsilon x_ix_j=0$ and $x_i(x_ix_j)=0$; here $w_ix_j=0$ because $w_i\in\mathfrak{m}^2\subset Z$.
For three different $x_i$ every product is zero, and for three equal ones there is nothing to check.
So the new multiplication is a law for every $\epsilon$.

Let $\epsilon\neq 0$ and put
\[
u_i=x_i/\epsilon+w_i/\epsilon^2 .
\]
Using $x_iw_i=0$ and $w_i^2=0$ we find
\[
u_i^2=\frac{w_i+\epsilon x_i}{\epsilon^2}=u_i,\qquad u_iu_j=0\quad(i\neq j).
\]
So the $u_i$ are pairwise orthogonal idempotents.
Each of them generates a one-dimensional ideal: we have $u_ix_i=(w_i+\epsilon x_i)/\epsilon=\epsilon u_i$, while $u_ix_j=0$ for $j\neq i$ and $u_iz=0$ for $z\in Z$.
The complementary idempotent is $u_0=1-\sum_iu_i$.
It satisfies $u_0z=z$ for $z\in Z$, so the complementary factor is $Ku_0\oplus Z$, with the remaining radical basis $z_1,\dots,z_l$ and the old products on $Z$.
It is isomorphic to $K\oplus Z$.
Hence for $\epsilon\neq 0$ the deformed algebra is isomorphic to
\[
K^k\times(K\oplus Z).
\]
If $K\oplus Z$ is smoothable, this product is smoothable by \cref{src:A:lem2}.
The structure constants are polynomials in $\epsilon$ and give the original law at $\epsilon=0$, so the closedness argument proves the claim.
The construction uses no division by the characteristic of the field.
We call it the splitting deformation.

\paragraph{Radical of cube zero with one or two quadratic forms.}
Assume $\mathfrak{m}^3=0$ and $1\le h\le 2$.
Write $\mathfrak{m}=V\oplus W$ with $W=\mathfrak{m}^2$, and choose a basis $w_1,\dots,w_h$ of $W$.
The product of two elements of $V$ lies in $W$, so it is given by $h$ symmetric bilinear forms on $V$, the coordinates of the product in $W$.
All other products of elements of $\mathfrak{m}$ vanish.
Conversely, any $h$ symmetric bilinear forms on $V$ define a law on $K\oplus V\oplus W$ by the same rule, because all products of three elements of the radical vanish.
So the tuples of $h$ symmetric forms are the points of an affine space $P$ that maps linearly to $\mathcal{H}_n(K)$, and the given algebra is one of its points.

Let $h=1$, and let $S$ be the symmetric matrix of the form in a basis $f_1,\dots,f_e$ of $V$.
Consider the open set of matrices $S$ whose leading principal minors $\Delta_1,\dots,\Delta_e$ are all nonzero.
It contains the identity matrix, so it is dense.
For such $S$ we orthogonalize.
Since $S(f_1,f_1)=\Delta_1\neq 0$, we may subtract from each $f_j$ with $j\ge 2$ the multiple $S(f_1,f_j)/S(f_1,f_1)$ of $f_1$.
The new vectors $f_2,\dots,f_e$ are orthogonal to $f_1$.
The change of basis is triangular with ones on the diagonal, so the leading principal minors have not changed, and the form on the span of the new $f_2,\dots,f_e$ has leading principal minors $\Delta_k/\Delta_1\neq 0$.
Repeating the step gives a basis $x_1,\dots,x_e$ of $V$ with $S(x_i,x_j)=0$ for $i\neq j$.
The pivots are nonzero, so this works also in characteristic two.
In the basis $x_1,\dots,x_e,w_1$ of $\mathfrak{m}$ the hypotheses of the splitting deformation hold with $Z=W$.
The complementary algebra $K\oplus W$ has a radical of square zero, so it is smoothable by the first case.
Hence the law of $S$ is smoothable.

Let $h=2$, and let $(B,C)$ be the pair of symmetric matrices of the two forms.
Consider the set of pairs for which $B$ is invertible and $B^{-1}C$ has distinct eigenvalues.
It is open, and it is not empty: take $B=I$ and a diagonal matrix $C$ with distinct entries.
For such a pair the operator $T=B^{-1}C$ is self-adjoint with respect to $B$, that is,
\[
B(Tx,y)=C(x,y)=B(x,Ty).
\]
Since $K$ is algebraically closed, $V$ has a basis $x_1,\dots,x_e$ of eigenvectors of $T$, with distinct eigenvalues $t_1,\dots,t_e$.
From $t_iB(x_i,x_j)=B(Tx_i,x_j)=B(x_i,Tx_j)=t_jB(x_i,x_j)$ we get $B(x_i,x_j)=0$ for $i\neq j$, so eigenvectors with different eigenvalues are orthogonal.
Since $B$ is nondegenerate, $B(x_i,x_i)\neq 0$.
Also $C(x_i,x_j)=t_jB(x_i,x_j)=0$ for $i\neq j$.
So both forms are diagonal in this basis.
Again the hypotheses of the splitting deformation hold with $Z=W$, the complementary algebra $K\oplus W$ has a radical of square zero, and the law of $(B,C)$ is smoothable.

It remains to pass from the open sets to all forms.
Let $p_0\in P$ be arbitrary and let $p_1\in P$ be a point of the open set just described.
The points $p_t=(1-t)p_0+tp_1$ define a law whose structure constants are polynomials in $t$.
The open set is the set where a certain polynomial with integer coefficients in the entries of the forms does not vanish.
The value of this polynomial at $p_t$ is a polynomial in $t$ that is nonzero at $t=1$.
So $p_t$ lies in the open set over an algebraic closure $\Omega$ of $K(t)$, and the argument above, applied over $\Omega$, shows that its law is smoothable over $\Omega$.
By \cref{src:A:lem2}, the law of $p_0$ is smoothable.
This linear interpolation proves smoothability for all initial forms, including alternating forms in characteristic two.

\paragraph{One-dimensional $\mathfrak{m}^2/\mathfrak{m}^3$ with $\mathfrak{m}^3\neq 0$.}
Suppose $\mathfrak{m}^3\neq 0$ and $\dim(\mathfrak{m}^2/\mathfrak{m}^3)=1$.
Put $V=\mathfrak{m}/\mathfrak{m}^2$ and choose $q\in\mathfrak{m}^2$ that spans $\mathfrak{m}^2$ modulo $\mathfrak{m}^3$.
The product of two elements of $\mathfrak{m}$, taken modulo $\mathfrak{m}^3$, defines a symmetric bilinear form $B\colon V\times V\to K$ by $xy\equiv B(x,y)\,q$.
Multiplication by $q$ defines a linear map $C\colon V\to\mathfrak{m}^3/\mathfrak{m}^4$.
Reading the identity $(xy)z=x(yz)$ modulo $\mathfrak{m}^4$ gives
\[
B(x,y)\,C(z)=B(y,z)\,C(x).
\]
The form $B$ is nonzero, because products of two elements of $\mathfrak{m}$ span $\mathfrak{m}^2$ and $\mathfrak{m}^2\neq\mathfrak{m}^3$.
The map $C$ is nonzero, because its image spans $\mathfrak{m}^3/\mathfrak{m}^4$, and $\mathfrak{m}^3\neq\mathfrak{m}^4$ since $\mathfrak{m}$ is nilpotent and $\mathfrak{m}^3\neq 0$.
Choose $x,y$ with $B(x,y)\neq 0$.
The identity shows that every $C(z)$ is a multiple of $C(x)$.
So $C$ has a one-dimensional image, and $C(z)=\ell(z)\,c_0$ for a nonzero linear form $\ell$ on $V$ and a nonzero vector $c_0$.
The identity becomes $B(x,y)\ell(z)=B(y,z)\ell(x)$.
Now use a vector $x_0$ with $\ell(x_0)=1$.
Putting $x=x_0$ gives $B(y,z)=B(x_0,y)\ell(z)$ for all $y$ and $z$.
For $y=x_0$ this reads $B(x_0,z)=B(x_0,x_0)\ell(z)$, and since $B$ is symmetric the same holds with $y$ in place of $z$.
Therefore
\[
B=c\,\ell\otimes\ell,\qquad c=B(x_0,x_0)\neq 0 .
\]

Let $x\in\mathfrak{m}$ be a lift of $x_0$.
Then $x^2$ is nonzero modulo $\mathfrak{m}^3$ and $x^3$ is nonzero modulo $\mathfrak{m}^4$, so this generator has a nonzero square and a nonzero cube in the successive graded pieces.
If the class of $y\in\mathfrak{m}$ lies in $\ker\ell$, then $yv\in\mathfrak{m}^3$ for every $v\in\mathfrak{m}$, because $B(y,v)=c\,\ell(y)\ell(v)=0$.
Hence a product of $k\ge 2$ elements of $\mathfrak{m}$, one of which has its class in $\ker\ell$, lies in $\mathfrak{m}^{k+1}$.
Since $V$ is spanned by $x_0$ and $\ker\ell$, it follows that
\[
\mathfrak{m}^k=Kx^k+\mathfrak{m}^{k+1}\qquad(k\ge 2).
\]
Let $L$ be the last degree, that is, the largest integer with $\mathfrak{m}^L\neq 0$.
Then $x^2,\dots,x^L$ is a basis of $\mathfrak{m}^2$, and all nonzero graded pieces of degree at least two are spanned by powers of $x$.
The Hilbert function is $(1,e,1,\dots,1)$ and $n=e+L$.
For $n\le 7$ and $e\ge 3$ the last degree $L$ is three or four, but the argument that follows works whenever this chain of powers occurs.

Choose lifts $y_1,\dots,y_{e-1}\in\mathfrak{m}$ of a basis of $\ker\ell$; together with $x$ they lift a basis of $V$.
Then $xy_i\in\mathfrak{m}^3$, so $xy_i=\sum_{k=3}^{L}a_{ik}x^k$.
Subtracting $\sum_{k=3}^{L}a_{ik}x^{k-1}$ from $y_i$, a combination of $x^2,\dots,x^{L-1}$, we may assume
\[
xy_i=0 .
\]
The products $y_iy_j$ lie in $\mathfrak{m}^2$, which is spanned by the chain $x^2,\dots,x^L$, and $x(y_iy_j)=(xy_i)y_j=0$.
Multiplication by $x$ sends $\sum_{k=2}^{L}c_kx^k$ to $\sum_{k=2}^{L-1}c_kx^{k+1}$, so its kernel on $\mathfrak{m}^2$ is $Kx^L$.
Hence
\[
y_iy_j=S_{ij}\,x^L
\]
for a symmetric matrix $S$.
In the basis $1,x,\dots,x^L,y_1,\dots,y_{e-1}$ the multiplication is now given by the powers of $x$, by $x^ky_i=0$, and by the matrix $S$.
This table is a law for every symmetric matrix $S$: a product of three basis elements of the radical that involves some $y_i$ vanishes in every bracketing, since $y_i$ kills the powers of $x$ and $x^L$ kills the radical.

Now we deform this one symmetric form to a diagonal one.
If the leading principal minors of $S$ are nonzero, orthogonalization as in the previous case replaces $y_1,\dots,y_{e-1}$ by a basis of their span in which $S$ is diagonal.
The new $y_i$ are still killed by $x$.
They satisfy the hypotheses of the splitting deformation with $Z$ the span of $x,x^2,\dots,x^L$: their mutual products vanish, they kill $Z$, their squares are multiples of $x^L$, which annihilates $\mathfrak{m}$, and $Z$ contains $\mathfrak{m}^2$.
The complement $K\oplus Z=K[x]/(x^{L+1})$ is generated by one element, so it is smoothable by \cref{src:A:cor1}.
Thus the law of $S$ is smoothable when the leading principal minors of $S$ are nonzero, and by the closedness argument for every $S$.

\paragraph{Lengths up to six.}
The cases treated so far cover every local algebra with $e\ge 3$ and $h\le 2$, and in particular every local algebra of length at most six with $e\ge 3$.
Indeed, if $\mathfrak{m}^3=0$ this is the case of a radical of square zero or the case of one or two quadratic forms.
If $\mathfrak{m}^3\neq 0$, then $\mathfrak{m}^2/\mathfrak{m}^3$ and $\mathfrak{m}^3$ are both nonzero, so $h=2$ and $\mathfrak{m}^2/\mathfrak{m}^3$ is one-dimensional; this is the only case with a nonzero third graded piece, and it was just treated.
Together with \cref{src:A:cor1} and \cref{src:A:lem2}, every algebra of length at most six is smoothable.
We use this in the remaining cases.

\paragraph{Hilbert function $(1,3,3)$.}
Suppose $n=7$, $e=3$, $h=3$ and $\mathfrak{m}^3=0$.
Write $\mathfrak{m}=V\oplus W$ with $W=\mathfrak{m}^2$, and let $x_1,x_2,x_3$ be a basis of $V$.
The quadratic monomials in $x_1,x_2,x_3$ span a space of dimension six, with basis
\[
x_1^2,\quad x_2^2,\quad x_3^2,\quad x_1x_2,\quad x_1x_3,\quad x_2x_3 .
\]
Multiplication maps this space onto $W$.
So its quotient by the kernel of multiplication has dimension three, and all cubic products vanish.
After the choice of a basis $w_1,w_2,w_3$ of $W$, the algebra is described by a $3\times 6$ matrix $\varphi$ of rank three, whose columns are the products of the six monomials.
Conversely, for every $3\times 6$ matrix $\varphi$ let $\lambda(\varphi)$ be the multiplication on the basis $1,x_1,x_2,x_3,w_1,w_2,w_3$ in which $x_ix_j$ is the column of $\varphi$ indexed by this monomial, and all other products of elements of the radical vanish.
This is a law, because all products of three elements of the radical vanish.
The map $\varphi\mapsto\lambda(\varphi)$ is linear.
For $g\in\GL_3(K)$ the law $\lambda(g\varphi)$ is isomorphic to $\lambda(\varphi)$, through the change of basis $g$ in $W$.

We claim that $\lambda(\varphi)$ is smoothable when $\varphi=(G\mid I_3)$, where $I_3$ is the identity matrix and $G$ belongs to a certain dense set of $3\times 3$ matrices.
Such a law will be a limit of the algebras of functions on seven distinct points of $K^3$ that are scaled towards the origin.

Let $e_1,e_2,e_3$ be the coordinate vectors of $K^3$, and consider seven points of the form
\[
0,\ e_1,\ e_2,\ e_3,\ a,\ b,\ c .
\]
The functions $1,x_1,x_2,x_3$ have linearly independent vectors of values at the first four points.
The six quadratic polynomials
\[
x_1^2-x_1,\quad x_2^2-x_2,\quad x_3^2-x_3,\quad x_1x_2,\quad x_1x_3,\quad x_2x_3
\]
vanish at the first four points.
In this way the first four points eliminate the constant and the linear functions, and the values of the six polynomials at a further point $v$ form the row
\[
q(v)=\bigl(v_1^2-v_1,\ v_2^2-v_2,\ v_3^2-v_3;\ v_1v_2,\ v_1v_3,\ v_2v_3\bigr).
\]
Write the three rows $q(a),q(b),q(c)$ as a $3\times 6$ array.
Let $D$ be its first three columns and $E$ its last three columns.

Suppose that the seven points are distinct and that $E$ is invertible.
Then the evaluations of
\[
1,\ x_1,\ x_2,\ x_3,\ x_1x_2,\ x_1x_3,\ x_2x_3
\]
are a basis of the algebra of functions on the seven points.
Indeed the matrix of their values is block triangular: the mixed monomials vanish at the first four points, and the two diagonal blocks are the invertible matrix of values of $1,x_1,x_2,x_3$ at $0,e_1,e_2,e_3$ and the matrix $E$.
Put $G=E^{-1}D$, and write $m_1=x_1x_2$, $m_2=x_1x_3$, $m_3=x_2x_3$.
The polynomial $x_i^2-x_i-\sum_kG_{ki}m_k$ vanishes at all seven points.
At the first four points each of its terms vanishes, and its values at $a,b,c$ form the $i$-th column of $D-EG=0$.
So in the algebra of functions on the seven points
\[
x_i^2=x_i+\sum_{k=1}^{3}G_{ki}\,m_k\qquad(i=1,2,3).
\]

Now scale all seven points by $\epsilon\in K$.
At nonzero $\epsilon$ the scaled points are distinct, and the algebra of functions on them is split.
The substitution $x_i\mapsto\epsilon x_i$ identifies it with the algebra of functions on the original points and multiplies a monomial of degree $d$ by $\epsilon^d$.
So the seven monomials above are again a basis, and the structure constants change as follows.
For two nonunit input monomials of total degree $s\ge 2$, the coefficient of an output basis monomial of degree $j\le 2$ is its old coefficient times $\epsilon^{s-j}$.
With a unit input the product is the identity.
Since $s-j\ge 0$, the transported law is polynomial in $\epsilon$.
Associativity holds for all nonzero $\epsilon$, hence identically, so we also have a law at $\epsilon=0$.
At $\epsilon=0$ only the coefficients with $s=j=2$ remain.
By the displayed relation these are the products $x_ix_j=m_k$, where $m_k$ is the mixed monomial $x_ix_j$ with $i\neq j$, and $x_i^2=\sum_kG_{ki}m_k$.
All products of higher total degree vanish.
So the law at $\epsilon=0$ is $\lambda(\varphi)$ for $\varphi=(G\mid I_3)$, in the basis $w_k=m_k$.
Its products of two linear monomials depend only on the row space of the array $(D\mid E)$, and the entries of $E^{-1}D$ are the coordinates of this row space in a standard chart of the Grassmannian of three-dimensional subspaces of $K^6$.
By the closedness argument on the line with coordinate $\epsilon$, the law $\lambda\bigl((G\mid I_3)\bigr)$ is smoothable.

Next we show that the matrices $G=E^{-1}D$ that arise in this way are dense among all $3\times 3$ matrices.
Consider the configuration
\[
a=e_1+e_2,\qquad b=e_1+e_3,\qquad c=e_2+e_3 .
\]
There $D=0$ and $E=I_3$, and the seven points are distinct in every characteristic.
The assignment $(a,b,c)\mapsto E^{-1}D$ is defined on the open set of $K^9$ where $E$ is invertible.
At the configuration above its derivative is the derivative of $D$, since the derivative of $E^{-1}$ is multiplied by $D=0$.
The entry of $D$ in the row of a point $v$ and in column $j$ is $v_j^2-v_j$, with derivative $(2v_j-1)\,dv_j$, and $2v_j-1=\pm1$ because $v_j$ is zero or one.
So the Jacobian matrix of the nine entries of $E^{-1}D$ in the nine coordinates of the points $a,b,c$ is, up to ordering, diagonal with entries $\pm 1$.
It is invertible in every characteristic.
A substitution of formal power series with invertible linear term has a formal inverse, which is built degree by degree from the inverse of the linear term.
Hence a polynomial relation between the nine entries of $E^{-1}D$, expanded at this configuration, would give a polynomial relation between nine independent variables after the inverse substitution.
So the nine entries are algebraically independent, and the assignment is dominant onto the Grassmann chart in every characteristic.
The configurations of seven distinct points with $E$ invertible form a nonempty open subset of $K^9$.
Their images therefore form a dense set $\mathcal{G}$ of $3\times 3$ matrices, and $\lambda\bigl((G\mid I_3)\bigr)$ is smoothable for $G\in\mathcal{G}$.

It remains to apply the closedness argument.
The matrices of rank three form an irreducible open subset of the space of all $3\times 6$ matrices, and the inverse image of the closed set $S_7(K)$ under $\varphi\mapsto\lambda(\varphi)$ is closed.
For $g\in\GL_3(K)$ and $G\in\mathcal{G}$ the law of $g\,(G\mid I_3)=(gG\mid g)$ is isomorphic to $\lambda\bigl((G\mid I_3)\bigr)$, hence smoothable.
The map $(g,G)\mapsto(gG\mid g)$ identifies $\GL_3(K)\times K^{3\times 3}$ with the open set of matrices whose last three columns are independent.
So the dominant chart and the changes of basis in $W$ give a dense set of matrices $\varphi$ with smoothable law.
By the closedness argument, $\lambda(\varphi)$ is smoothable for every $\varphi$.
This covers all local algebras with Hilbert function $(1,3,3)$.
The proof includes characteristic two: the coordinates of $\varphi$ are the coefficients on the quadratic monomials themselves, and we never pass to the polarized bilinear forms, which would divide by two.

\paragraph{Hilbert function $(1,e,2,1)$.}
Now let the Hilbert function be $(1,e,2,1)$, so that $\mathfrak{m}^4=0$.
Put $V=\mathfrak{m}/\mathfrak{m}^2$, $W=\mathfrak{m}^2/\mathfrak{m}^3$ and $L=\mathfrak{m}^3$; their dimensions are $e,2,1$.
Choose a basis vector $l$ of $L$.
Multiplication induces a symmetric bilinear map $B\colon V\times V\to W$ whose image spans $W$, and a bilinear map $C\colon V\times W\to K$, defined by $vw=C(v,w)\,l$.
Both are well defined because $\mathfrak{m}\cdot\mathfrak{m}^3=0$, and $C$ is nonzero because $\mathfrak{m}^3=\mathfrak{m}\cdot\mathfrak{m}^2$ is nonzero.
The product of three elements of $\mathfrak{m}$ is $C(v,B(v',v''))\,l$, so the function $C(v,B(v',v''))$ is symmetric in its three entries.
We call this the triple symmetry.
Consider the linear map $W\to V^*$ that sends $w$ to $C(-,w)$.
It is nonzero and $W$ has dimension two, so its rank is two or one.

Suppose the rank is two, so that $W\to V^*$ is injective.
Let $N\subset V$ be the common annihilator of $W$, that is, the set of $v$ with $C(v,w)=0$ for all $w$.
It has dimension $e-2$.
For $y\in N$ and $v,v'\in V$ the triple symmetry gives $C(v',B(y,v))=C(y,B(v',v))=0$.
So $B(y,v)$ lies in the kernel of $W\to V^*$, and by injectivity
\[
B(y,v)=0\qquad(y\in N,\ v\in V).
\]
Choose $x_1,x_2\in\mathfrak{m}$ whose classes span a complement of $N$ in $V$, and $y_1,\dots,y_{e-2}\in\mathfrak{m}$ that lift a basis of $N$.
The products $x_ay_i$ and $y_iy_j$ lie in $\mathfrak{m}^3=Kl$, since $B(y_i,-)=0$.
Multiplication by $x_1$ and $x_2$ defines an isomorphism $W\to K^2$, namely $w\mapsto(C(x_1,w),C(x_2,w))$.
Indeed the functional $C(-,w)$ vanishes on $N$, so it is determined by its values at $x_1$ and $x_2$, and $W\to V^*$ is injective.
Hence for each $i$ there is an element $t_i\in\mathfrak{m}^2$ with $x_at_i=x_ay_i$ for $a=1,2$.
We subtract $t_i$ from $y_i$, and get
\[
x_1y_i=x_2y_i=0 .
\]
The $y_i$ annihilate $\mathfrak{m}^2$, because their classes lie in $N$ and $\mathfrak{m}\cdot\mathfrak{m}^3=0$.
So these adjustments have not changed the mutual products of the $y_i$, which are given by a single symmetric form with values in $L$,
\[
y_iy_j=S_{ij}\,l .
\]
Let $Z$ be the span of $x_1,x_2$ and $\mathfrak{m}^2$.
Then $Z$ contains $\mathfrak{m}^2$, the $y_i$ kill $Z$, and $l$ annihilates $\mathfrak{m}$.
As in the case of the chain of powers, the table stays a law when $S$ is replaced by an arbitrary symmetric matrix, because a product of three basis elements that involves some $y_i$ vanishes in every bracketing.
We deform $S$ to the case where it is diagonal: if its leading principal minors are nonzero, we orthogonalize the $y_i$ and apply the splitting deformation, which splits off all $e-2$ of these generators.
The complementary algebra $K\oplus Z$ has length six, so it is smoothable by the cases already established.
The closedness argument extends smoothability to every $S$, and in particular to the given algebra.

Suppose the rank is one.
Then $C(v,w)=\ell(v)\,k(w)$ for nonzero linear forms $\ell$ on $V$ and $k$ on $W$.
We write $\ell(x)$, $k(u)$, $B(x,y)$ and so on also for elements of $\mathfrak{m}$ and $\mathfrak{m}^2$, meaning the values at their classes.
Choose $x\in\mathfrak{m}$ with $\ell(x)\neq 0$; after rescaling $\ell$ and $k$ we may take $\ell(x)=1$.
The triple symmetry says that $\ell(v)\,k(B(v',v''))$ is symmetric in its three entries.
Evaluating at $x$, as in the case of the chain of powers, we get
\[
k(B(v,v'))=\gamma\,\ell(v)\,\ell(v'),\qquad \gamma=k(B(x,x)).
\]
Here $\gamma\neq 0$, since otherwise the image of $B$ would lie in $\ker k$ and $B$ would not be surjective.
Put $u=x^2$.
Then $k(u)=\gamma\neq 0$ and $x^3=xu=\ell(x)k(u)\,l=\gamma\,l\neq 0$.
We now take $x^3$ as the basis vector $l$ of $L$, which only rescales $C$ and $k$.
So $u=x^2$ and $l=x^3$ span the chain of powers of $x$ in their graded positions.
Let $z\in\mathfrak{m}^2$ lift a basis vector of the line $\ker k\subset W$.
Then $u,z,l$ is a basis of $\mathfrak{m}^2$.
Both $z$ and $l$ annihilate the radical: for $l$ this holds because $\mathfrak{m}^4=0$, and for $z$ because $vz=\ell(v)k(z)\,l=0$ for $v\in\mathfrak{m}$.

Choose $y_1,\dots,y_{e-1}\in\mathfrak{m}$ that lift a basis of $\ker\ell$; together with $x$ they lift a basis of $V$.
Since $k(B(x,y_i))=\gamma\,\ell(x)\ell(y_i)=0$, the product $xy_i$ is a combination of $z$ and $l$.
Subtracting a multiple of $u$ from $y_i$ removes the component along $l$, because $xu=l$.
In the same way $k(B(y_i,y_j))=0$, so $y_iy_j$ is a combination of $z$ and $l$.
Also $y_iu=\ell(y_i)k(u)\,l=0$, and $u^2=0$ because $\mathfrak{m}^4=0$.
So the full list of nonzero products of the basis $x,y_1,\dots,y_{e-1},u,z,l$ of the radical has the form
\[
x^2=u,\qquad xu=l,\qquad xy_i=b_iz,\qquad y_iy_j=A_{ij}z+B_{ij}l .
\]
All other products are zero.
Here $b$ is a vector, and $A$ and $B$ are symmetric matrices of size $e-1$, which we also regard as symmetric bilinear forms on the span $Y$ of the $y_i$.
From here on $B$ denotes this matrix; the product map $V\times V\to W$ is not used again.

This table is associative for every choice of $b$, $A$ and $B$.
Indeed a product of two basis elements lies in the span of $u,z,l$.
The elements $z$ and $l$ multiply the radical to zero, and $u$ multiplies every basis element to zero except $x$.
So the only triple of basis elements of the radical that can give a nonzero product is the triple $x,x,x$.
The triples $(b,A,B)$ are therefore the points of an affine space of laws, and the given algebra is one of them.

Deform the forms to the open set where $A$ is invertible and $A^{-1}B$ has distinct eigenvalues.
For such $(b,A,B)$, choose $v\in Y$ with $A(v,-)=-b$, where $b$ is regarded as the linear form $y_i\mapsto b_i$ on $Y$.
Replace $x$ by $x'=x+v$ and $u$ by $u'=x'^2$.
Then
\[
x'y_i=\bigl(b_i+A(v,y_i)\bigr)z+B(v,y_i)\,l=B(v,y_i)\,l ,
\]
so $x'y_i$ is a multiple of $l$.
Moreover
\[
u'=u+\bigl(2b(v)+A(v,v)\bigr)z+B(v,v)\,l=u+b(v)\,z+B(v,v)\,l,
\]
since $A(v,v)=-b(v)$.
It follows that $x'u'=xu=l$ and $y_iu'=0$.
Now subtract the multiple $B(v,y_i)\,u'$ from $y_i$.
This kills the products $x'y_i$.
The pair of forms has not changed, since $y_iu'=0$ and $u'^2=0$.
As in the case of two quadratic forms, the operator $A^{-1}B$ is self-adjoint with respect to $A$, and a basis of eigenvectors diagonalizes the two forms simultaneously.
In the resulting basis the new generators have mutual products zero, and their squares lie in the span of $z$ and $l$, which annihilates the radical.
They kill the span $Z$ of $x',u',z,l$, which contains $\mathfrak{m}^2$.
The splitting deformation removes these $e-1$ generators and leaves the algebra $K\oplus Z$ of length five, which is smoothable.
So the laws in the open set are smoothable, and smoothability of the initial law follows by the closedness argument.
No step of this case divides by two or three.

\paragraph{End of the proof.}
For $n\le 7$ the cases above exhaust the possible sizes of the radical filtration.
Let $e\ge 3$, so that $h\le 3$.
The algebras with $h\le 2$ were treated before the case $(1,3,3)$.
If $h=3$, then $n=7$ and $e=3$.
Either $\mathfrak{m}^3=0$, and the Hilbert function is $(1,3,3)$; or the second graded piece $\mathfrak{m}^2/\mathfrak{m}^3$ has dimension one, which gives the chain of powers; or it has dimension two, and the function is $(1,3,2,1)$.
The proof for the function $(1,e,2,1)$ had no restriction on $e$, which gives the second assertion.
This completes the proof.
\end{proof}

\section{Special fibers of the integral split-law closure through length ten}\label{sec:src:B}
For ranks eight, nine and ten, \cref{src:4.3} depends on a statement about a scheme over the integers.
Recall from \cref{sec:src:4.1} that $X_r\subset\mathcal{H}_r$ is the closure over $\Z$ of the split laws of length $r$, the integral split-law closure.
Its fiber over a prime $p$, taken over an algebraic closure of $\F_p$, contains the split closure $S_r(\overline{\F}_p)$.
It could contain further irreducible components.
By the dimension criterion of \cref{src:4.2}, there are none as soon as the nonsmoothable laws in that fiber form a set of dimension less than
\[
d_r=r(r-1),
\]
the dimension of the split closure.
The goal of this appendix is to verify this for $r=8,9,10$ in every characteristic, and so to rule out extra geometric components of the special fibers of $X_r$.

For $r\le 7$ there is nothing to do, because every law is smoothable by \cref{src:A.2}.
From length eight on there are nonsmoothable algebras, and we have to count parameters.
A nonsmoothable algebra has a nonsmoothable local factor, so the main task is to bound the dimension of the set of local laws with a given radical Hilbert function.
We do this with presentations.
A local algebra with $e$ generators is a quotient of a polynomial ring in $e$ variables, and its relations are organized by a finite set of exponent vectors, the standard monomials.
Counting the coefficients that can occur in the relations bounds the number of parameters.
Each algebra is counted once for every choice of generators, and we subtract the dimension of these choices.
For most Hilbert functions this coarse count is already below $d_r$.
For the others we remove further parameters, either by associativity or by choosing the generators in a normalized way.

At length ten one family resists every such count.
The local laws with Hilbert function $(1,6,3)$ form an irreducible set of dimension $90=d_{10}$.
For this family we argue differently.
We exhibit one such law with integer coefficients such that the scheme $\mathcal{H}_{10}$ is regular at its reduction modulo every prime.
Regularity leaves room for only one irreducible component through that point.
This component is the closure of the family $(1,6,3)$, and it is different from $X_{10}$.
The regularity comes from a bound on a tangent space, which is a bound on the rank of an explicit integer matrix.
The rank is certified by integer minors whose greatest common divisor is one, so the bound holds modulo every prime.

Throughout, $K$ is an algebraically closed field of arbitrary characteristic.
Laws, split laws, the scheme $\mathcal{H}_r$ and the split closure $S_r(K)$ are as in \cref{sec:src:4.1}, and a law is called local if its algebra is local.
For a local algebra with radical $\mathfrak{m}$ we write $e=\dim\mathfrak{m}/\mathfrak{m}^2$ for its embedding dimension and $h=(h_0,h_1,\dots)$ with $h_k=\dim\mathfrak{m}^k/\mathfrak{m}^{k+1}$ for its radical Hilbert function, with trailing zeros omitted.
The local laws of length $r$ with a given Hilbert function form a constructible subset of $\mathcal{H}_r(K)$, which we call a stratum.
Dimensions of sets of laws are always taken in $\mathcal{H}_r(K)$, that is, in the coordinates given by the structure constants.

\subsection{Presentations of local algebras and the coarse count}\label{sec:src:B.1}

This subsection sets up the count.
We describe a local algebra by generators and relations that involve finitely many coefficients, bound the number of coefficients by a combinatorial quantity, and prove the inequality that turns such a bound into a bound for the dimension of a set of laws.

Let $\mathfrak{m}$ be the radical of a local algebra of length $r$ over $K$, and let $e$ be its embedding dimension.
A tuple of minimal generators is a tuple $g_1,\dots,g_e\in\mathfrak{m}$ whose classes form a basis of $\mathfrak{m}/\mathfrak{m}^2$.
Since $\mathfrak{m}$ is nilpotent, such a tuple generates the algebra, which becomes a quotient $K[x_1,\dots,x_e]/I$ with $x_i\mapsto g_i$.
We have $\mathfrak{m}^r=0$, and the $g_i$ are independent modulo $\mathfrak{m}^2$, so
\[
(x_1,\dots,x_e)^r\subset I\subset(x_1,\dots,x_e)^2 .
\]
Order the monomials by increasing degree and, within each degree, by a fixed lexicographic order.
The initial monomial of a polynomial is its smallest monomial in this order.
Modulo $(x_1,\dots,x_e)^r$ only finitely many monomials are left, and the order works as a finite elimination order: if we replace the initial monomial of an element of $I$ by its tail, the remaining terms with opposite sign, then only later monomials appear.
So repeated replacement terminates, because terms of degree at least $r$ vanish.
A monomial of degree less than $r$ is called standard if it is not the initial monomial of an element of $I$.
Let $D\subset\N^e$ be the set of exponents of the standard monomials.
It has the following properties.
\begin{enumerate}[label=(\roman*)]
\item The set $D$ is a downset: if $\alpha\in D$ and $\beta\le\alpha$ in every coordinate, then $\beta\in D$.
This holds because a multiple of an initial monomial is again initial or of degree at least $r$.
\item The set $D$ contains zero and every unit vector, because $I\subset(x_1,\dots,x_e)^2$.
\item The standard monomials form a basis of the quotient, by triangular elimination.
So $D$ has size $r$.
\item The number of elements of $D$ of degree $k$ is $h_k$.
Indeed the order respects the degree filtration: the reduction of a monomial of degree at least $k$ only involves monomials of degree at least $k$, so the standard monomials of degree at least $k$ form a basis of $\mathfrak{m}^k$.
\end{enumerate}
We call $D$ the standard downset of the presentation.

The relations are attached to the corners of $D$.
A corner is an exponent $\beta\notin D$ all of whose immediate predecessors $\beta-\epsilon_i$, for $\beta_i>0$, belong to $D$; here $\epsilon_i$ is the $i$-th unit vector.
We write $\partial_{\min}D$ for the set of corners; they are the minimal exponents outside $D$.
For every corner $\beta$, reduction of $x^\beta$ gives a relation
\[
x^\beta=\sum_{\alpha\in D}c_{\beta,\alpha}\,x^\alpha
\]
in the algebra.
Its right side is the tail of the relation.
The tail involves only standard monomials that are later than $x^\beta$ in the order, and these have degree at least $|\beta|$.
We define the coarse count
\begin{equation}\label{eq:src:B.1}
c(D)=\sum_{\beta\in\partial_{\min}D}\#\{\alpha\in D:\ |\alpha|\ge|\beta|\}.
\end{equation}
It counts, for each corner, all standard monomials of degree at least $|\beta|$.
This ignores the restriction that a standard monomial of degree exactly $|\beta|$ can occur in the tail only if it is later than $x^\beta$, so $c(D)$ overcounts the available coefficients.

For example, let $e=2$ with variables $x,y$, and order the quadratic monomials as $x^2,xy,y^2$.
The downset $D=\{1,x,y,y^2\}$ has the corners $x^2$, $xy$ and $y^3$, and $c(D)=1+1+0=2$.
The two tail coefficients are those of the relations $x^2=\alpha y^2$ and $xy=\beta y^2$.
For the downset $\{1,x,y,x^2\}$ the coarse count is also $2$, but here the standard monomial $x^2$ comes before the corners $xy$ and $y^2$, so both tails are zero and the coarse count overcounts.

The corner relations determine every other reduction.
A product of a standard monomial with a variable is either standard or divisible by $x^\beta$ for some corner $\beta$, a minimal outside divisor.
In the second case we replace $x^\beta$ by its tail and continue with the monomials that appear.
The result expresses the multiplication table in the basis of standard monomials through polynomials in the tail coefficients.
No denominators occur, because the corner relations are monic.

For a fixed downset $D$, the tuples of tail coefficients that arise from presentations with standard downset $D$ form a subset of the affine space $K^{c(D)}$, which we call the chart of $D$.
Not every point of $K^{c(D)}$ arises.
The relations have to be consistent, which includes associativity, and the coefficients excluded by the order have to be zero.
These conditions can only reduce the dimension, so the chart of $D$ has dimension at most $c(D)$.
More generally, we say that a set of presentations lies in charts with at most $b$ parameters if, for every downset $D$, the tuples of tail coefficients of its presentations with standard downset $D$ are contained in a constructible subset of $K^{c(D)}$ of dimension at most $b$.

To compare presentations with laws we use frames.
A frame is a basis of $K^r$ whose first vector is the unit vector $e_0$.
The frames are the invertible $r\times r$ matrices with first column $e_0$, so they form a variety of dimension $r^2-r=d_r$.
The table of a law in a frame is the law obtained by writing the multiplication in that basis, and a law is recovered from a frame together with its table in this frame.
A presentation of a law by a tuple $g$ of minimal generators gives a frame, namely the monomials $g^\alpha$ for $\alpha\in D$, in a fixed order that starts with $\alpha=0$.
The table of the law in this frame is the multiplication table of the standard monomials.
We will also use frames of the radical that are normalized in other ways.
In each case we count a polynomial family of multiplication tables in such frames, add $d_r$ for the frame, and subtract the dimension of the set of frames that are allowed for one given law.

The following lemma is the basic form of this count.
It bounds the dimension of a set of local laws by the number of parameters of their presentations.

\begin{lemma}\label{src:B.1}
Let $\mathcal{C}$ be a constructible class of local laws of length $r$ and embedding dimension $e$.
Suppose that every presentation of a law of $\mathcal{C}$ on a tuple of minimal generators belongs to charts with at most $b$ parameters.
Then the dimension of $\mathcal{C}$ in the law coordinates of $\mathcal{H}_r(K)$ is at most
\begin{equation}\label{eq:src:B.2}
d_r+b-e(r-1),\qquad d_r=r(r-1).
\end{equation}
In particular one may take for $b$ the maximum of $c(D)$ over all standard downsets $D$ of the class.
This is an upper bound; it does not assert that all the tail coefficients are independent.
\end{lemma}

\begin{proof}
We transport each presentation from its monomial basis to the fixed basis of $K^r$, which costs $d_r$ frame parameters.
Consider the incidence set of all tuples that consist of a law $\lambda\in\mathcal{C}$, its residue character, a tuple $g$ of minimal generators of its radical, and the monomial reduction table of the presentation defined by $g$.
The residue character is the homomorphism from the algebra to $K$; for a local algebra over an algebraically closed field it is unique, and the radical is its kernel.
The bases and the incidence conditions are described by polynomial equalities and by the nonvanishing of determinants, namely the nilpotency of the kernel of the character and the condition that the standard monomials in $g$ form a basis.
So the incidence set is constructible.

A point of the incidence set is determined by the reduction table and by the frame formed by the standard monomials in $g$, since these two determine the law, and the frame contains $g$.
The reduction tables lie in charts with at most $b$ parameters, and the frames have $d_r$ parameters.
Taking the union over the finitely many downsets, the incidence set has dimension at most $b+d_r$.

Now fix a law $\lambda\in\mathcal{C}$ with radical $\mathfrak{m}$.
The tuples of minimal generators form a nonempty open subset of the affine space $\mathfrak{m}^e$, which has dimension $e(r-1)$.
For each such tuple the monomial reductions and the frame are determined.
So every fiber of the incidence set over $\mathcal{C}$ has dimension $e(r-1)$.
The fiber dimension inequality of \cref{src:3.7} gives \eqref{eq:src:B.2}.
\end{proof}

The same argument applies when the allowed frames are restricted by other normalizations, and we will use it in this form.

\begin{remark}\label{src:B.1:rem1}
Let $\mathcal{C}\subset\mathcal{H}_r(K)$ be a constructible set of laws.
Suppose that to every law in $\mathcal{C}$ is attached a set of allowed frames of dimension at least $k$, that the pairs of a law and an allowed frame form a constructible set, and that the tables of the laws of $\mathcal{C}$ in their allowed frames lie in a constructible set of dimension at most $N$.
Then
\[
\dim\mathcal{C}\le d_r+N-k .
\]
Indeed a pair of a law and an allowed frame is determined by the table and the frame, so these pairs form a set of dimension at most $N+d_r$.
Its fibers over $\mathcal{C}$ have dimension at least $k$, and \cref{src:3.7} applies.
The lower bound $k$ for the dimension of the frame choices has to be verified for every law of $\mathcal{C}$.
We call this inequality the frame count.
\end{remark}

For a local law that is already known to be smoothable, a dimension bound can be obtained without counting presentations.

\begin{lemma}\label{src:B.1:lem1}
Let $r>1$.
Over every algebraically closed field, in every characteristic, the smoothable local laws of length $r$ form a set of dimension less than $d_r$.
In particular this holds for the local laws of embedding dimension at most two.
\end{lemma}

\begin{proof}
The discriminant of a law is the determinant of its trace pairing, which sends two basis vectors to the trace of multiplication by their product.
It is a polynomial in the structure constants.
For a split algebra the trace pairing is the identity matrix in the basis of primitive idempotents, so the discriminant does not vanish on split laws.
For a local algebra of length $r>1$ the radical is nonzero and nilpotent.
Multiplication by a product with a nilpotent element is nilpotent and has trace zero, so the trace pairing is degenerate and the discriminant vanishes.
Both statements hold in every characteristic.
A smoothable local law therefore lies in the split closure $S_r(K)$, which is irreducible of dimension $d_r$, and in its proper closed subset where the discriminant is zero.
This subset has dimension less than $d_r$.
The last assertion follows from \cref{src:A:cor1}, which rests on the surface Hilbert scheme theorem.
\end{proof}

\subsection{The count through length nine}\label{sec:src:B.2}

We now apply \cref{src:B.1} to all local laws of length eight and nine.
By \eqref{eq:src:B.2}, a class of local laws has dimension less than $d_r$ as soon as all its standard downsets satisfy $c(D)<e(r-1)$.
So we list all standard downsets of size $r$, compute their coarse counts, and compare with the threshold $e(r-1)$.
At length eight the comparison succeeds for every downset.
At length nine it fails for six Hilbert functions, and for these we remove further coordinates of the charts by associativity.
At the end of the subsection we pass from local laws to all laws.

The downsets are enumerated by a finite recurrence.
Fix the embedding dimension $e$, and let $\mathcal{D}_{e,a}$ be the set of downsets of size $a$ in $\N^e$ that contain zero and every unit vector.
We start with
\[
\mathcal{D}_{e,e+1}=\bigl\{\{0,\epsilon_1,\dots,\epsilon_e\}\bigr\},
\]
where the $\epsilon_i$ are the coordinate unit vectors.
For each member $D$ of $\mathcal{D}_{e,a}$, consider every $\beta=\alpha+\epsilon_i$ with $\alpha\in D$.
Keep the candidates $\beta$ outside $D$ for which every predecessor $\beta-\epsilon_j$ with $\beta_j>0$ belongs to $D$; these are the corners of $D$.
Adjoin each of them to $D$ individually.
The resulting sets, collected without duplicates, form $\mathcal{D}_{e,a+1}$.
This enumerates all standard downsets.
Indeed every set produced is a downset that contains zero and the unit vectors.
Conversely, if we delete a maximal member of degree at least two from a downset of size $a+1>e+1$, we get a downset of size $a$ of which the deleted member is a corner, so by induction every such downset is produced.
Evaluating \eqref{eq:src:B.1} on each member is then a finite computation with integers.
No geometric approximation of dimensions enters at this step.
The enumeration and the counts can be reproduced with the code that accompanies this paper.

\Cref{tab:SB:count89} gives the result for lengths eight and nine and embedding dimension at least three.
For each pair $(r,e)$ it lists the number of downsets, the largest coarse count, and the threshold $e(r-1)$.

\begin{table}[ht]
\centering
\begin{tabular}{ccrrr}
\toprule
$r$ & $e$ & Number of downsets & Maximum $c(D)$ & $e(r-1)$\\
\midrule
8 & 3 & 97 & 20 & 21\\
8 & 4 & 172 & 27 & 28\\
8 & 5 & 110 & 28 & 35\\
8 & 6 & 21 & 20 & 42\\
8 & 7 & 1 & 0 & 49\\
\midrule
9 & 3 & 195 & 25 & 24\\
9 & 4 & 512 & 36 & 32\\
9 & 5 & 550 & 42 & 40\\
9 & 6 & 216 & 40 & 48\\
9 & 7 & 28 & 27 & 56\\
9 & 8 & 1 & 0 & 64\\
\bottomrule
\end{tabular}
\caption{Standard downsets of size $r$ in $\N^e$ and their largest coarse counts, for $r=8,9$.}
\label{tab:SB:count89}
\end{table}

Thus every local law of length eight with $e\ge 3$ already has a strict dimension bound.
For length nine the coarse count reaches the threshold when $e$ is $3$, $4$ or $5$.
Grouping the downsets by their Hilbert function $h=(h_0,h_1,\dots)$, with trailing zeros omitted, the functions for which some downset reaches the threshold are the six in \cref{tab:SB:exceptions9}.

\begin{table}[ht]
\centering
\begin{tabular}{lrr}
\toprule
$h$ & Maximum $c(D)$ & Threshold\\
\midrule
$(1,3,1,1,1,1,1)$ & 25 & 24\\
$(1,4,1,1,1,1)$ & 36 & 32\\
$(1,4,2,1,1)$ & 34 & 32\\
$(1,4,2,2)$ & 32 & 32\\
$(1,5,1,1,1)$ & 42 & 40\\
$(1,5,2,1)$ & 40 & 40\\
\bottomrule
\end{tabular}
\caption{The Hilbert functions at length nine for which the coarse count reaches the threshold $e(r-1)$.}
\label{tab:SB:exceptions9}
\end{table}

The next proposition says that the local laws never fill a set as large as the split closure, up to length nine.

\begin{proposition}\label{src:B.2}
Over every algebraically closed field, the locus of local laws of length $r$ has dimension strictly less than $d_r$ for $2\le r\le 9$.
\end{proposition}

The proof treats the six exceptional functions one by one.
In each case associativity expresses some coordinates of the chart as polynomials in the other coordinates, and sometimes in one or two auxiliary quantities.
The chart then lies in the graph of a polynomial map, and its dimension drops by the number of coordinates that were expressed.

\begin{proof}
The locus of local laws of length $r$ is the union of finitely many strata, so it suffices to bound each stratum.
For $r\le 7$ every law is smoothable by \cref{src:A.2}, and for embedding dimension at most two by \cref{src:A:cor1}.
In these cases \cref{src:B.1:lem1}, the discriminant argument, gives the bound.
For $r=8$ and $e\ge 3$, \cref{tab:SB:count89} and \eqref{eq:src:B.2} suffice.
For $r=9$ and $e\ge 3$ they suffice for all Hilbert functions except the six in \cref{tab:SB:exceptions9}.
For five of these we show that every chart has dimension less than the threshold, by eliminating coordinates in the coarse count, and then apply \cref{src:B.1}.
The sixth is smoothable.

\paragraph{Stretched functions.}
We call a Hilbert function stretched if $h_2=\dots=h_s=1$, where $s$ is its last degree, and we assume $s\ge 4$.
Let $D$ be a standard downset with such a function.
Its element of degree three has all its quadratic divisors in $D$, and $D$ has only one element of degree two.
So this cubic monomial has only one quadratic divisor, and a cubic monomial with only one quadratic divisor is the cube of a variable.
So the cubic standard monomial is $x^3$ for a variable $x$, and the unique quadratic standard monomial is the square $x^2$.
In the same way all higher standard monomials are powers $x^j$.
Let $y_1,\dots,y_{e-1}$ be the other variables.
All quadratic monomials other than $x^2$ are corners.
Write their relations as
\[
xy_i=f_i(x),\qquad y_iy_j=f_{ij}(x),
\]
with right sides in the span of $x^2,\dots,x^s$, and $x^{s+1}=0$.
Write $f_j(x)=\sum_{k=2}^{s}f_{j,k}x^k$.
Associativity gives
\[
xf_{ij}(x)=y_if_j(x)=\sum_{k=2}^{s}f_{j,k}\,x^{k-1}f_i(x).
\]
Here the first equality is $x(y_iy_j)=y_i(xy_j)$, and the second uses $y_ix^k=x^{k-1}(xy_i)$.
The powers $x^2,\dots,x^s$ are linearly independent.
The coefficient of $x^{k+1}$ on the left side is the coefficient of $x^k$ in $f_{ij}$.
So comparing coefficients of $x^{k+1}$ for $2\le k<s$ determines the coefficients of $x^2,\dots,x^{s-1}$ in every $f_{ij}$ as polynomials in the coefficients of the $f_i$.
There are $\binom{e}{2}$ unordered pairs $i\le j$, so at least $\binom{e}{2}(s-2)$ coordinates of the $f_{ij}$ are determined in terms of the $f_i$.
The three stretched functions at length nine have $(e,s)=(3,6),(4,5),(5,4)$, and we get the bounds
\[
25-12<24,\qquad 36-18<32,\qquad 42-20<40 .
\]
The coarse count includes coefficients that the order within a degree forces to be zero.
The elimination applies to the coarse count all the same: the chart lies in the graph of a polynomial map on the remaining coordinates.

\paragraph{The function $(1,4,2,1,1)$.}
The standard monomial of degree four has only one cubic divisor, so it is $x^4$ for a variable $x$, and $x^2$, $x^3$ are standard.
Let
\[
a=x^2,\qquad c=x^3,\qquad d=x^4,
\]
and let $b$ be the other quadratic standard monomial.
For two generators $v,w$ write the quadratic part of the product $vw$ as $A_{vw}a+B_{vw}b$.
Since $ab$ and $b^2$ lie in $\mathfrak{m}^4=Kd$, we have
\[
a^2=d,\qquad ab=\mu d,\qquad b^2=\nu d
\]
for scalars $\mu,\nu$.
All products of total degree at least five vanish.
For $v,w$ among the three generators other than $x$, the identity $x^2(vw)=(xv)(xw)$ yields
\[
A_{vw}+\mu B_{vw}=A_{xv}A_{xw}+\mu\bigl(A_{xv}B_{xw}+B_{xv}A_{xw}\bigr)+\nu B_{xv}B_{xw}.
\]
Both sides are the coefficient of $d$: on the left $a\cdot(vw)=A_{vw}a^2+B_{vw}ab$, and on the right only the quadratic parts of $xv$ and $xw$ contribute.
The three generators other than $x$ have six unordered products.
At most one of them is the standard monomial $b$, so at least five are corners, and for these $A_{vw}$ is a coordinate of the chart.
Adjoin the two auxiliary coordinates $\mu,\nu$, which are functions on the chart.
Then solve the equation for the at least five distinct $A_{vw}$.
The right hand sides involve none of them: besides $\mu$, $\nu$ and the coordinates $B_{vw}$, they contain only coordinates of products with the factor $x$.
So the chart lies in the graph of a polynomial map on the other coordinates together with $\mu$ and $\nu$.
This bounds the dimension of the chart by $34+2-5<32$.

\paragraph{The function $(1,4,2,2)$.}
Up to renaming the variables there are just two possible shapes for the standard monomials of degree two and three, namely
\[
\{x^2,u^2;\ x^3,u^3\},\qquad \{x^2,xu;\ x^3,x^2u\}.
\]
Indeed a cubic monomial that is not a cube needs at least two distinct quadratic divisors, and one with three different variables needs three.
With just two standard quadratic monomials, two different mixed cubics cannot occur, and a mixed cubic $x^2u$ must be accompanied by the pure cube $x^3$.
Let $a=x^2$ and $c=x^3$, and let $b$ and $d$ be the other quadratic and the other cubic standard monomial.
Again $A_{vw},B_{vw}$ are the quadratic coordinates of the product of two generators $v,w$.
The three unordered products of the two generators other than $x$ and $u$ are corners.
In the rest of this case $v$ and $w$ denote generators other than $x$ and $u$.
Since $\mathfrak{m}^4=0$, only the quadratic coefficients matter when a product of two generators is multiplied by a generator.

In the first shape $b=u^2$ and $d=u^3$.
Let $M_c$ be the $c$-coordinate of $xb$, and $N_c$ that of $ua$.
Using
\[
va=x(xv),\qquad vb=u(uv),\qquad xa=c,\qquad ub=d,
\]
we compare the $c$-coordinates of the two sides of $x(vw)=v(xw)$ and obtain
\[
A_{vw}+M_cB_{vw}=A_{xw}\bigl(A_{xv}+M_cB_{xv}\bigr)+B_{xw}A_{uv}N_c .
\]
Adjoining the two coordinates $M_c,N_c$ and solving for the three $A_{vw}$ bounds the dimension by $32+2-3<32$.

In the second shape $b=xu$ and $d=x^2u$, so that $xb=ua=d$.
Let $Q_c$ be the $c$-coordinate of $ub$.
The same comparison, now using $vb=u(xv)$, gives
\[
A_{vw}=A_{xw}A_{xv}+B_{xw}B_{xv}Q_c .
\]
Adjoin one coordinate and solve for three, which bounds the dimension by $32+1-3<32$.
These equalities compare coefficients of monomials.
No division by a constant coming from a polarization occurs.

\paragraph{The function $(1,5,2,1)$.}
Finally, every local algebra with the function $(1,5,2,1)$ is smoothable by \cref{src:A.2}.
So this stratum lies in the locus of \cref{src:B.1:lem1} and has dimension less than $d_9$.

The bounds obtained hold for every downset with the given Hilbert function, hence for the charts of all presentations, as \cref{src:B.1} requires.
Together they prove the assertion.
\end{proof}

It remains to treat laws that are not local.
Such a law is a product of local laws of smaller lengths, written in a frame of the whole space.
The next lemma bounds what the frame contributes.
We say that a set of laws of length $r'$ is stable under changes of frame if with a law it contains the table of this law in every frame of $K^{r'}$.
The strata, and the locus of all local laws, have this property.

\begin{lemma}\label{src:B.2:lem1}
Let $r=r_1+\dots+r_k$.
For each $i$ let $\mathcal{C}_i$ be a constructible set of local laws of length $r_i$ that is stable under changes of frame.
Let $\mathcal{C}$ be the set of laws of length $r$ whose algebra is a product of local algebras with laws in $\mathcal{C}_1,\dots,\mathcal{C}_k$.
Then
\[
\dim\mathcal{C}\le\Bigl(d_r-\sum_i d_{r_i}\Bigr)+\sum_i\dim\mathcal{C}_i .
\]
In particular, if $\dim\mathcal{C}_i<d_{r_i}$ for some $i$ and $\dim\mathcal{C}_j\le d_{r_j}$ for the others, then $\dim\mathcal{C}<d_r$.
\end{lemma}

\begin{proof}
Start with the parameters of the local laws and an arbitrary frame of $K^r$, that is, with the tuples $(\lambda_1,\dots,\lambda_k,F)$ in which $\lambda_i\in\mathcal{C}_i$ and $F$ is a frame of $K^r$.
They form a constructible set of dimension $\sum_i\dim\mathcal{C}_i+d_r$.
The product of the algebras of the $\lambda_i$ has a basis made of the bases of the factors, modified as in the proof of \cref{src:A:lem2} so that its first vector is the unit.
The law of the product in this basis depends polynomially on the $\lambda_i$.
To the tuple we attach this law, written in the frame $F$.
The image of this map is $\mathcal{C}$.
Now change the frames of the blocks: let $g_i$ be a frame of $K^{r_i}$ for each $i$.
Together the $g_i$ define a change of basis of the product that fixes its unit.
If we replace each $\lambda_i$ by its table in the frame $g_i$, and $F$ by its composition with the inverse of this change of basis, we get another tuple with the same image.
The new laws are again in $\mathcal{C}_i$, and different choices of $(g_1,\dots,g_k)$ give different frames.
So changing the block frames while transporting their laws is a free reparametrization inside the fiber, of dimension $\sum_id_{r_i}$.
Every nonempty fiber therefore has dimension at least $\sum_id_{r_i}$, and the dimension inequality of \cref{src:3.7} gives the bound.
\end{proof}

\begin{corollary}\label{src:B.2:cor1}
Let $r$ be eight or nine.
Over every algebraically closed field, the nonsmoothable laws of length $r$ lie in a constructible set of dimension less than $d_r$.
Consequently, in every characteristic the geometric special fiber of $X_r$ coincides with the field split closure.
\end{corollary}

\begin{proof}
Products of smoothable algebras are smoothable by \cref{src:A:lem2}, so a nonsmoothable law has a nonsmoothable local factor.
By \cref{src:A.2} this factor has length at least eight.
At $r=8$ a nonsmoothable law is therefore local, and the local laws form a set of dimension less than $d_8$ by \cref{src:B.2}.
At $r=9$ a nonsmoothable law is local, or it is the product of a local law of length eight and the law of length one.
The local laws of length nine have dimension less than $d_9$ by \cref{src:B.2}.
In the second case we apply \cref{src:B.2:lem1} with the local laws of length eight, of dimension less than $d_8$, and the single law of length one, of dimension $0=d_1$.
The resulting class has dimension less than $d_9$.
So every nonsmoothable class has strictly smaller dimension than the split closure.
The last assertion is the dimension exclusion of \cref{src:4.2}.
\end{proof}

Together with \cref{src:4.1}, the corollary gives the conclusion of \cref{src:4.3} for ranks eight and nine.
The statement for rank ten in \cref{src:4.3} contains this consequence for multiplication, and its proof needs the next two subsections.

\subsection{Length ten away from one stratum}\label{sec:src:B.3}

At length ten the coarse count is no longer enough for many Hilbert functions, and for one of them no count can succeed.
This subsection bounds the dimension of every stratum of local laws of length ten except the stratum $(1,6,3)$, and shows that this last stratum is irreducible of dimension $90=d_{10}$.
The next subsection deals with it by a different argument.

At $r=10$ the same enumeration of downsets gives \cref{tab:SB:count10}.
The threshold of \cref{src:B.1} is now $9e$.

\begin{table}[ht]
\centering
\begin{tabular}{crrr}
\toprule
$e$ & Number of downsets & Maximum $c(D)$ & $9e$\\
\midrule
3 & 377 & 30 & 27\\
4 & 1370 & 45 & 36\\
5 & 2195 & 56 & 45\\
6 & 1486 & 60 & 54\\
7 & 385 & 54 & 63\\
8 & 36 & 35 & 72\\
9 & 1 & 0 & 81\\
\bottomrule
\end{tabular}
\caption{Standard downsets of size ten in $\N^e$ and their largest coarse counts.}
\label{tab:SB:count10}
\end{table}

The Hilbert functions for which the coarse count of some downset attains the threshold are the fifteen functions in \cref{tab:SB:exceptions10}.
The last column of the table indicates the kind of bound that we use for each of them.
The stretched functions are treated as in \cref{src:B.2}.
The entry ``Normalized chain'' refers to the functions $(1,e,b,1,\dots,1)$, for which we work in a frame built on the powers of one element.
The entry ``Two cubic directions'' refers to the function $(1,4,2,2,1)$, where $\mathfrak{m}^3/\mathfrak{m}^4$ has dimension two.
The entries on the last grade refer to the functions $(1,e,b,c)$ with $c=1$ or $c=2$, for which we count the multiplication maps between the graded pieces.
The entry ``Horizontal component'' refers to \cref{sec:src:B.4}.

\begin{table}[ht]
\centering
\begin{tabular}{lrl}
\toprule
$h$ & Maximum $c(D)$ & Method\\
\midrule
$(1,3,1,1,1,1,1,1)$ & 30 & Stretched\\
$(1,3,2,1,1,1,1)$ & 28 & Normalized chain\\
$(1,3,3,1,1,1)$ & 27 & Normalized chain\\
$(1,4,1,1,1,1,1)$ & 45 & Stretched\\
$(1,4,2,1,1,1)$ & 43 & Normalized chain\\
$(1,4,2,2,1)$ & 41 & Two cubic directions\\
$(1,4,3,1,1)$ & 41 & Normalized chain\\
$(1,4,3,2)$ & 39 & Two-dimensional last grade\\
$(1,5,1,1,1,1)$ & 56 & Stretched\\
$(1,5,2,1,1)$ & 54 & Normalized chain\\
$(1,5,2,2)$ & 52 & Two-dimensional last grade\\
$(1,5,3,1)$ & 51 & One-dimensional last grade\\
$(1,6,1,1,1)$ & 60 & Stretched\\
$(1,6,2,1)$ & 58 & One-dimensional last grade\\
$(1,6,3)$ & 54 & Horizontal component\\
\bottomrule
\end{tabular}
\caption{The Hilbert functions at length ten for which the coarse count attains the threshold $9e$, with the method used for each.}
\label{tab:SB:exceptions10}
\end{table}

The following lemma collects what the counts give at length ten.

\begin{lemma}\label{src:B.3}
Every stratum of local laws of length ten other than the one with Hilbert function $(1,6,3)$ has dimension strictly less than $90$, over every algebraically closed field.
The stratum $(1,6,3)$ is irreducible of dimension $90$.
\end{lemma}

The proof goes through \cref{tab:SB:exceptions10}.
For the stretched functions the elimination of \cref{src:B.2} suffices.
For the other functions the monomial charts are too coarse, and we use the frame count of \cref{src:B.1:rem1} instead.
We choose a frame of the radical adapted to the algebra, for instance one that contains the powers of an element $x$ whose highest power is nonzero, and normalize the other frame vectors so that many products with $x$ vanish.
Associativity then leaves few free entries in the multiplication table.
On the other side, a given law has many normalized frames, and their number of parameters is subtracted.

\begin{proof}
Local laws of embedding dimension at most two are smoothable, and \cref{src:B.1:lem1} gives the strict bound.
For every Hilbert function with $e\ge 3$ that does not appear in \cref{tab:SB:exceptions10}, all coarse counts are below the threshold, and \eqref{eq:src:B.2} gives the strict bound.
For the four stretched functions we subtract $\binom{e}{2}(s-2)$ as in the proof of \cref{src:B.2}, with $s=7,6,5,4$ respectively.
The resulting bounds for the charts are
\[
30-15<27,\qquad 45-24<36,\qquad 56-30<45,\qquad 60-30<54 .
\]
The remaining cases need finer estimates.

\paragraph{Chains: $h=(1,e,b,1,\dots,1)$ with last degree $s\ge 4$.}
In this case $b$ denotes $h_2$.
Put $q=b-1$, so that $r=e+b+s-1$.
The frame will be built on an element whose $s$-th power is nonzero.
To find one, take any presentation.
Its standard monomial in the largest degree $s$ is unique, and it has just one divisor of degree $s-1$, because $h_{s-1}=1$.
So it is a pure power $x^s$ of a variable.
Hence some element $x$ of the radical has $x^s\neq 0$.
This argument uses monomials and no polarization, which matters in small characteristic.

Fix $x\in\mathfrak{m}$ with $x^s\neq 0$.
Then $x^k\notin\mathfrak{m}^{k+1}$ for $k\le s$, so the chain $x^2,\dots,x^s$ is linearly independent, and the powers from $x^3$ onward form a basis of $\mathfrak{m}^3$.
We build a frame in three steps.
\begin{enumerate}[label=(\roman*)]
\item Complete the chain to a basis of $\mathfrak{m}^2$ by elements $b_1,\dots,b_q$.
Multiplication by $x$ maps the initial part $x^2,\dots,x^{s-1}$ of the chain onto a basis of $\mathfrak{m}^3$.
So we can subtract from each $b_a$ a combination of $x^2,\dots,x^{s-1}$ and normalize to $xb_a=0$.
\item Complete $x$ by elements $y_1,\dots,y_{e-1}\in\mathfrak{m}$ to a lift of a basis of $\mathfrak{m}/\mathfrak{m}^2$.
The product $xy_i$ lies in $\mathfrak{m}^2$.
Subtracting from $y_i$ a combination of $x,x^2,\dots,x^{s-1}$ removes the components of $xy_i$ along the chain, so that
\[
xy_i=\sum_a\lambda_{ia}b_a .
\]
These adjustments keep the set $x,y_1,\dots,y_{e-1}$ independent modulo $\mathfrak{m}^2$.
\item The frame is $1,x,y_1,\dots,y_{e-1},x^2,\dots,x^s,b_1,\dots,b_q$.
\end{enumerate}
We call a frame of this form, with $xb_a=0$ and $xy_i\in\spn(b_1,\dots,b_q)$, normalized.

Next we determine the multiplication table in a normalized frame.
We have
\[
x^ky_i=0\quad(k\ge 2),\qquad x^kb_a=0\quad(k\ge 1).
\]
The product $b_ab_l$ lies in $\mathfrak{m}^4$, which is spanned by $x^4,\dots,x^s$, and $x$ kills it.
The kernel of multiplication by $x$ on the span of the chain is $Kx^s$, so
\[
b_ab_l=\mu_{al}\,x^s
\]
with a symmetric matrix $\mu$.
The product $y_ib_a$ lies in $\mathfrak{m}^3$.
Comparing multiplication by $x$ on $y_ib_a$ with $(xy_i)b_a=\sum_l\lambda_{il}\,b_lb_a$ gives
\[
y_ib_a=\Bigl(\sum_l\lambda_{il}\mu_{la}\Bigr)x^{s-1}+\nu_{ia}\,x^s .
\]
Finally $x(y_iy_j)=y_i(xy_j)=\sum_a\lambda_{ja}\,y_ib_a$ determines every coefficient of $x^2,\dots,x^{s-1}$ in $y_iy_j$.
Only the $q$ coordinates of $y_iy_j$ on the $b_a$ and its coordinate on $x^s$ remain free.
Thus all multiplication tables in normalized frames are determined by at most
\begin{equation}\label{eq:src:B.3}
N_0=2q(e-1)+\binom{q+1}{2}+b\binom{e}{2}
\end{equation}
scalar parameters: the $q(e-1)$ entries of $\lambda$, the $q(e-1)$ entries of $\nu$, the $\binom{q+1}{2}$ entries of $\mu$, and $b=q+1$ free coordinates for each of the $\binom{e}{2}$ unordered products $y_iy_j$.
The two orientations of the same associativity identity, $y_i(xy_j)=y_j(xy_i)$, also require
\begin{equation}\label{eq:src:B.4}
\sum_a\lambda_{ja}\nu_{ia}=\sum_a\lambda_{ia}\nu_{ja}\qquad(i\neq j),
\end{equation}
by comparing the coefficients of $x^s$.
For $q\ge 1$ and $e\ge 3$ there is at least one such equation, and it is a nonzero polynomial in the counted coordinates over every field, since its two sides use different variables.
So the tables of the laws of the stratum in normalized frames lie in a set of dimension at most $N_0-1$.

Now we count the normalized frames of a fixed law.
We claim that they have at least
\begin{equation}\label{eq:src:B.5}
K_0'=r-1+qb+(e-1)(e+b-1)
\end{equation}
dimensions of choices.
Firstly, the condition $x^s\neq 0$ is open and nonempty in the radical, which gives $r-1$.
Secondly, multiplication by the chosen $x$ maps $\mathfrak{m}^2$ onto $\mathfrak{m}^3$, so its kernel on $\mathfrak{m}^2$ has dimension $b$.
The normalized $b_1,\dots,b_q$ are the elements of this kernel whose classes modulo $Kx^s$ are independent.
They form an open set of choices, which contributes $qb$.
Thirdly, the $y_i$ lie in the preimage, under multiplication by $x$, of the span of the $b_a$.
Multiplication by $x$, followed by the projection of $\mathfrak{m}^2$ onto the span of the chain along the span of the $b_a$, is a linear map of rank $s-1$ on $\mathfrak{m}$, because the images of $x,\dots,x^{s-1}$ give the basis of the chain.
So this preimage has dimension $r-s=e+b-1$ in the radical.
The condition that $x,y_1,\dots,y_{e-1}$ are independent modulo $\mathfrak{m}^2$ is open, and it is nonempty by the normalization in step (ii).
This gives $(e-1)(e+b-1)$ and proves \eqref{eq:src:B.5}.

By the frame count of \cref{src:B.1:rem1}, the stratum has dimension at most $d_r+N_0-1-K_0'$.
At length ten the values are as follows.
\begin{center}
\begin{tabular}{ccccc}
\toprule
$e$ & $b$ & $s$ & $N_0$ & $K_0'$\\
\midrule
3 & 2 & 6 & 11 & 19\\
3 & 3 & 5 & 20 & 25\\
4 & 2 & 5 & 19 & 26\\
4 & 3 & 4 & 33 & 33\\
5 & 2 & 4 & 29 & 35\\
\bottomrule
\end{tabular}
\end{center}
In every case $N_0-1<K_0'$.
In the fourth row the two uncorrected counts are equal, so there the strict bound needs \eqref{eq:src:B.4}.

\paragraph{The function $(1,4,2,2,1)$.}
Here $\mathfrak{m}^5=0$ and $\mathfrak{m}^4$ has dimension one.
We distinguish two cases, according to whether some fourth power is nonzero.

First suppose that some $x\in\mathfrak{m}$ has $x^4\neq 0$.
Put
\[
a=x^2,\qquad c=x^3,\qquad d=x^4 .
\]
Then $d$ spans $\mathfrak{m}^4$.
We build a normalized frame in three steps.
\begin{enumerate}[label=(\roman*)]
\item Choose $u\in\mathfrak{m}^3$ that extends $c,d$ to a basis of $\mathfrak{m}^3$ and satisfies $xu=0$.
This is possible because $xu\in\mathfrak{m}^4=Kd$ and $xc=d$: we subtract a multiple of $c$ from $u$.
\item Choose $b\in\mathfrak{m}^2$ that extends $a,c,u,d$ to a basis of $\mathfrak{m}^2$, with $xb=\eta u$ for a scalar $\eta$.
Here we subtract multiples of $a$ and $c$ from $b$, which removes the components of $xb$ along $c=xa$ and $d=xc$.
\item Complete $x$ with three generators $y_1,y_2,y_3$, chosen so that
\[
xy_i=\lambda_ib+\kappa_iu .
\]
Here we subtract multiples of $x,a,c$ from $y_i$, which removes the components of $xy_i$ along $a$, $c$ and $d$.
\end{enumerate}
All these adjustments are compatible with the basis conditions.
The frame is $1,x,y_1,y_2,y_3,a,b,c,u,d$.

The products of total degree at least five vanish, and
\begin{alignat*}{3}
a^2&=d, &\qquad ab&=0, &\qquad b^2&=\mu d,\\
y_ia&=\lambda_i\eta u, &\qquad y_ic&=y_id=0, & &\\
y_iu&=\nu_id, &\qquad y_ib&=\lambda_i\mu c+\rho_iu+\sigma_id. & &
\end{alignat*}
Indeed $ab=x(xb)=\eta\,xu=0$, and $b^2$ and $y_iu$ lie in $\mathfrak{m}^4=Kd$.
Further $y_ia=x(xy_i)=\lambda_i\,xb+\kappa_i\,xu=\lambda_i\eta u$ and $y_ic=x(y_ia)=0$.
The last equality follows by multiplying $y_ib\in\mathfrak{m}^3$ by $x$ and using $(xy_i)b=\lambda_ib^2+\kappa_iub=\lambda_i\mu d$: this determines the coefficient of $c$, since $xc=d$ and $xu=xd=0$.
The other association of the product of $x$, $b$ and $y_i$, namely $(xb)y_i=\eta\,uy_i=\eta\nu_id$, gives
\[
\eta\nu_i=\lambda_i\mu .
\]
Write the five coordinates of $y_iy_j$ on $a,b,c,u,d$ as $A_{ij},B_{ij},C_{ij},U_{ij},D_{ij}$.
Comparing $x(y_iy_j)=A_{ij}c+\eta B_{ij}u+C_{ij}d$ and $y_i(xy_j)=\lambda_j\,y_ib+\kappa_j\,y_iu$ gives
\begin{align*}
A_{ij}&=\lambda_i\lambda_j\mu,\\
\eta B_{ij}&=\lambda_j\rho_i,\\
C_{ij}&=\lambda_j\sigma_i+\kappa_j\nu_i .
\end{align*}
The middle relation holds in both orientations, that is, also with $i$ and $j$ exchanged.

The whole table is determined by the following quantities, which we count: $\eta$, the two vectors $\lambda,\kappa$, the scalar $\mu$, the vector $\nu$, the two vectors $\rho,\sigma$, and the three symmetric arrays $B,U,D$.
There are at most
\[
1+6+1+3+6+18=35
\]
parameters.
If $\eta\neq 0$, the three $\nu_i$ and the six $B_{ij}$ can be solved from the relations above on this open set, which gives at most $26$.
If $\eta=0$ and $\lambda=0$, four coordinates vanish, which gives $31$.
If $\eta=0$ and some $\lambda_j\neq 0$, then $\mu=0$ and all $\rho_i=0$, which gives at most $30$.
Thus the tables in normalized frames lie in a set of dimension at most $31$.

For a fixed law the choices of a normalized frame have at least
\[
9+2+3+18=32
\]
dimensions.
Firstly, $x$ lies in a nonempty open subset of the radical.
Secondly, $u$ lies in the two-dimensional kernel of multiplication by $x$ on $\mathfrak{m}^3$, outside the line $Kd$.
Thirdly, $b$ lies in the three-dimensional preimage of $Ku$ in $\mathfrak{m}^2$ under multiplication by $x$, with its open basis condition.
Fourthly, each $y_i$ lies in a six-dimensional preimage, obtained by setting the three projections of $xy_i$ on $a,c,d$ to zero.
The surjectivity of multiplication by $x$ onto these projections, and the explicit subtractions above, verify these dimensions and show that the sets of choices are not empty.
Subtracting the dimension of the fiber as in \cref{src:B.1:rem1}, the laws of this case form a set of dimension at most $90+31-32<90$.

In the complementary case every fourth power of an element of the radical vanishes.
Take any presentation.
Its unique standard monomial of degree four cannot be a pure power.
With only two standard quadratic monomials, a mixed quartic can only be $x^3u$ for two different generators $x,u$: the alternative $x^2u^2$, or any quartic with three or more variables, needs at least three quadratic divisors.
Then
\[
a=x^2,\qquad b=xu,\qquad c=x^3,\qquad d=x^2u,\qquad l=x^3u
\]
form a basis of $\mathfrak{m}^2$, in the degrees $2,2,3,3,4$, and $x^4=0$.
The pairs $(x,u)$ of vectors of the radical with these basis properties form a nonempty open set of dimension $18$.
Multiplication by $x$ maps $\mathfrak{m}$ onto $\mathfrak{m}^2$: the images of $x,u,a,b,d$ are $a,b,c,d,l$.
So its kernel in the radical has dimension four.
Complete $x,u$ with two generators $y,z$ in that kernel; for this we subtract from two arbitrary lifts suitable combinations of the five vectors $x,u,a,b,d$.
The possible pairs $(y,z)$ form a nonempty open set of dimension eight in the product of two copies of the kernel.
So the frames $1,x,u,y,z,a,b,c,d,l$ of this kind have at least $26$ dimensions of choices for a fixed law.

In such a frame multiplication by $x$ is completely fixed.
The five coordinates of $u^2$ in $\mathfrak{m}^2$ determine $ub=xu^2$ and $ud=x^2u^2$, and the other products
\[
ua=d,\qquad uc=l,\qquad ul=0
\]
are fixed.
Among the quadratic basis vectors we have
\[
a^2=0,\qquad ab=l,\qquad b^2=x^2u^2,
\]
and the products of an element of $\mathfrak{m}^2$ with an element of $\mathfrak{m}^3$ vanish.
The five additional unordered products $yu,zu,y^2,yz,z^2$ are killed by $x$.
So they belong to the kernel of $x$ on $\mathfrak{m}^2$, which is $Kc+Kl$, and they contribute at most ten more coordinates.
All products of $y,z$ with $a,b,c,d,l$ are zero, since each of these monomials contains a factor $x$.
Thus at most $15$ parameters determine the table in these frames, which is less than the dimension $26$ of the frame choices.
By \cref{src:B.1:rem1} the laws of this case form a set of dimension less than $90$.
This handles the case of a mixed quartic also in characteristic two, without deducing a nonzero pure power from a mixed product.

\paragraph{Functions $(1,e,b,c)$ with $\mathfrak{m}^4=0$.}
Here $b=h_2$ and $c=h_3$, and $r=1+e+b+c$.
A law of such a stratum determines its residue character, whose kernel is the radical, and the flag $\mathfrak{m}^3\subset\mathfrak{m}^2$ inside the radical.
The choice of the character and of the flag contributes
\[
K_1=r-1+e(b+c)+bc
\]
parameters: we choose a plane of dimension $b+c$ in the radical, which has dimension $r-1$, and then a plane of dimension $c$ inside it.
On each standard chart of the flags we fix compatible splittings $\mathfrak{m}=V\oplus W\oplus L$, with $\mathfrak{m}^2=W\oplus L$ and $\mathfrak{m}^3=L$.
The multiplication is then specified by three maps.
Firstly, there is a surjective symmetric form $B\colon\Sym^2V\to W$, that is, a symmetric bilinear map on $V$ with values in $W$; here $\dim V=e$ and $\dim W=b$.
Secondly, there is an arbitrary form $D\colon\Sym^2V\to L$ of the same kind, with $\dim L=c$.
Thirdly, there is a bilinear map $C\colon V\times W\to L$ whose image spans $L$.
The product of $v,v'\in V$ is $B(v,v')+D(v,v')$, the product of $v\in V$ and $w\in W$ is $C(v,w)$, and all other products of elements of the radical vanish.
By associativity the scalar components of $C(v,B(v',v''))$ are symmetric in all three arguments; we call this the triple symmetry.
Set
\[
n=\binom{e+1}{2},
\]
the number of coefficients of a symmetric bilinear form on $V$.
The stratum has dimension at most $K_1$ plus the dimension of the set of triples $(B,D,C)$ that can occur.

Let $c=1$.
View $C$ as a linear map $W\to V^*$, and let $k\ge 1$ be its rank.
The maps of rank $k$ form a set of dimension $k(e+b-k)$.
For fixed $C$, choose bases of $W$ and $V$ so that the first $k$ basis vectors of $W$ are sent to the first $k$ dual coordinate vectors of $V$, and the other basis vectors of $W$ to zero.
The triple symmetry then involves only the first $k$ coordinate forms of $B$.
If one argument lies in the common annihilator of the first $k$ dual coordinate vectors, the triple is zero; for the first argument this is clear, and for the others it follows by symmetry.
Hence every argument can be taken in the quotient of $V$ by this annihilator, which has dimension $k$.
So the triple symmetry forces the first $k$ coordinate forms of $B$ to be the slices of a single symmetric trilinear form on a $k$-dimensional quotient of $V$.
The space of such trilinear forms has dimension $\binom{k+2}{3}$, the number of unordered triples of basis vectors, in every characteristic.
The other $b-k$ coordinate forms of $B$ are unconstrained.
Together with the $n$ coefficients of $D$, an upper bound for the dimension of the stratum is
\begin{equation}\label{eq:src:B.6}
K_1+n+\max_{1\le k\le b}\left[k(e+b-k)+\binom{k+2}{3}+(b-k)n\right].
\end{equation}
For $(e,b)=(5,3)$ we have $K_1=32$ and $n=15$, and the maximum is $38$, attained at $k=1$.
For $(e,b)=(6,2)$ we have $K_1=29$ and $n=21$, and the maximum is $29$, attained at $k=1$.
So \eqref{eq:src:B.6} evaluates to $85$ and $79$ respectively, both less than $90$.

Let $c=2$.
The two scalar components $C_1,C_2\colon W\to V^*$ of $C$ are linearly independent, because the image of $C$ spans $L$.
We use the following elementary fact.
If $\ell$ is a nonzero linear form on $V$ and $Q$ a bilinear form on $V$ such that $\ell(v)Q(v',v'')$ is symmetric in its three entries, then $Q$ is a multiple of $\ell\otimes\ell$.
To see this, let $\ell(x_0)=1$.
Comparing the value at $(x_0,v',v'')$ with the value at $(v',x_0,v'')$ gives $Q(v',v'')=\ell(v')\,Q(x_0,v'')$.
So $Q(v',v'')$ vanishes when $v'$ lies in the kernel of $\ell$, and by the symmetry of $Q$ also when $v''$ does.
Hence $Q=Q(x_0,x_0)\,\ell\otimes\ell$.

We claim that the pencil spanned by $C_1$ and $C_2$ has a member of rank at least two.
Otherwise $C_1$ and $C_2$ are two independent maps of rank one whose sum has rank at most one.
Write $C_i(v,w)=\ell_i(v)\,u_i^*(w)$ with $\ell_i\in V^*$ and $u_i^*\in W^*$.
If $\ell_1,\ell_2$ are independent and $u_1^*,u_2^*$ are independent, the sum has rank two.
So the two maps share either the line of $\ell_i$ or the line of $u_i^*$.
In the former case they are $\ell\otimes u^*$ and $\ell\otimes v^*$ with independent $u^*,v^*\in W^*$.
The triple symmetry and the elementary fact force both $u^*B$ and $v^*B$ to be multiples of $\ell\otimes\ell$.
Then a nonzero combination of $u^*$ and $v^*$ vanishes on the image of $B$, contrary to the surjectivity of $B$.
In the latter case they are $\ell_1\otimes u^*$ and $\ell_2\otimes u^*$ with independent $\ell_1,\ell_2$.
Then the nonzero form $u^*B$ must be a multiple of the squares of two independent linear forms, namely of $\ell_1\otimes\ell_1$ and of $\ell_2\otimes\ell_2$, which is also impossible.

We cover the possible pencils by finitely many fixed linear combinations.
A minor of size two of $C_1+tC_2$ is a polynomial of degree at most two in $t$.
So if it is not identically zero, it is nonzero at one of any three distinct scalar values of $t$.
Together with the other generator $C_2$, three fixed values of $t$ therefore give four fixed members of the pencil, one of which has rank at least two.
So we may choose the first component with rank $k\ge 2$, without a cost in dimension.
For this first component and $B$ the count is the one made for $c=1$.

For a fixed surjective $B$, the second components that are compatible with $B$ under the triple symmetry form a vector space of dimension at most $eb-e+1$.
Indeed restrict the linear compatibility conditions to the space of maps of the shape $v^*\otimes\ell$, that is, $(v,w)\mapsto\ell(v)\,v^*(w)$, for a fixed nonzero $v^*\in W^*$ and arbitrary $\ell\in V^*$.
This space has dimension $e$.
As $v^*B$ is nonzero, the elementary fact leaves at most one dimension of $\ell$.
So there are at least $e-1$ independent linear conditions on the full space of dimension $eb$.
Together with the count for the first component and the $2n$ coefficients of $D$, this gives the upper bound
\begin{equation}\label{eq:src:B.7}
K_1+2n+(eb-e+1)+\max_{2\le k\le b}\left[k(e+b-k)+\binom{k+2}{3}+(b-k)n\right].
\end{equation}
For $(e,b)=(4,3)$ we have $K_1=35$, $n=10$ and $eb-e+1=9$, and the maximum is $24$, attained at $k=2$.
For $(e,b)=(5,2)$ we have $K_1=33$, $n=15$ and $eb-e+1=6$, and the maximum is $14$.
So the bounds are respectively $88$ and $83$, both strict.
This settles all functions of \cref{tab:SB:exceptions10} except $(1,6,3)$.

\paragraph{The function $(1,6,3)$.}
For the last function every law is specified by three data.
Firstly, its residue character, with $9$ parameters.
Secondly, the square $\mathfrak{m}^2$ of the radical, a subspace of dimension three in the radical; these subspaces form a Grassmannian of dimension $3\cdot 6$.
Thirdly, a surjective symmetric product $\Sym^2K^6\to K^3$, with $63$ parameters.
The parameters form a nonempty open subset of a vector bundle over the bundle of Grassmannians over the space of characters.
This set is irreducible.
Its map to laws is injective at every geometric point, because a law determines the character, the square subspace and the induced product on the quotient.
The dimension of the stratum is therefore exactly
\[
9+18+63=90,
\]
and the stratum is irreducible.
\end{proof}

\subsection{The stratum \texorpdfstring{$(1,6,3)$}{(1,6,3)} and an integer tangent certificate}\label{sec:src:B.4}

By \cref{src:B.3} the stratum $(1,6,3)$ has the same dimension $90$ as the split closure.
Because of this equality we cannot appeal to the strict dimension criterion of \cref{src:4.2} without further work.
What that criterion needs in its general form is a bound for the nonsmoothable laws that lie in the special fibers of $X_{10}$.
A priori such a fiber could contain an irreducible component, different from the split closure, whose general member is a law of type $(1,6,3)$; we call such an extra component of a fiber vertical.
To exclude it we must show that some law of this type lies outside the scheme $X_{10}$ in every characteristic.
It is not enough to exhibit a law that is nonsmoothable over the algebraic closure of $\F_p$, because that only says that the law lies outside the split closure of the field, which may be smaller than the fiber of $X_{10}$.
The certificate below therefore controls the law scheme over the integers.

The tool is the tangent space.
For a law $\mu$ with integer structure constants and a field $k$, the relative tangent dimension of $\mu$ over $k$ is the dimension of the Zariski tangent space, at the point $\mu$, of the fiber $\mathcal{H}_{10}\otimes k$ of the full law scheme.
The proposition gives one law of type $(1,6,3)$ for which this dimension is at most $90$ in every characteristic.
Since the stratum has dimension $90$, this is the smallest value that a law of this type can have.
The proposition also gives a law of length eight that is nonsmoothable in every characteristic, so \cref{src:A.2} does not extend to length eight.

\begin{proposition}\label{src:B.4}
There is a law of length ten with integer structure constants and Hilbert function $(1,6,3)$ whose relative tangent dimension in the full law scheme $\mathcal{H}_{10}$ is at most $90$ over every field, and whose reduction at every prime is outside the integral split-law closure $X_{10}$.
Consequently the geometric stratum $(1,6,3)$ meets every special fiber of $X_{10}$ in a subset of dimension less than $90$.
There is also an explicit law of length eight with Hilbert function $(1,4,3)$ whose tangent dimension is at most $49$ in every characteristic; it is nonsmoothable in all characteristics.
\end{proposition}

The proof has three steps.
Firstly, the tangent space of a fiber of $\mathcal{H}_{10}$ at a law is the solution space of a linear system with integer coefficients, the linearized associativity equations.
We bound its dimension by $90$ in every characteristic by exhibiting minors of the system whose determinants have no common prime factor.
Secondly, the laws of type $(1,6,3)$ form an irreducible family over $\Z$.
Its closure $W$ in $\mathcal{H}_{10}$ has relative dimension $90$ and passes through the reduction $z$ of our law modulo any prime $p$.
The tangent bound makes the local ring of $\mathcal{H}_{10}$ at $z$ regular of dimension $91$, hence a domain, so $W$ is the only irreducible component through $z$.
Thirdly, $X_{10}$ is irreducible of the same dimension and differs from $W$, because the discriminant vanishes on $W$ and not on $X_{10}$.
So $X_{10}$ cannot pass through $z$.

\begin{proof}
For length ten take the basis $1,v_1,\dots,v_6,w_1,w_2,w_3$.
All products of two elements of the radical that involve some $w_k$ are zero.
The products $v_iv_j$ for $i\le j$ are combinations of $w_1,w_2,w_3$ with the coefficients listed in \cref{tab:SB:law10}.

\begin{table}[ht]
\centering
\begin{tabular}{cl@{\qquad}cl@{\qquad}cl}
\toprule
$ij$ & Coefficients & $ij$ & Coefficients & $ij$ & Coefficients\\
\midrule
$11$ & $(1,0,0)$ & $23$ & $(1,1,0)$ & $44$ & $(0,1,1)$\\
$12$ & $(0,0,-1)$ & $24$ & $(-1,1,-1)$ & $45$ & $(-1,1,0)$\\
$13$ & $(1,1,1)$ & $25$ & $(-1,-1,-1)$ & $46$ & $(1,0,-1)$\\
$14$ & $(1,0,-1)$ & $26$ & $(1,1,1)$ & $55$ & $(0,0,1)$\\
$15$ & $(-1,-1,0)$ & $33$ & $(1,-1,0)$ & $56$ & $(-1,1,0)$\\
$16$ & $(1,0,0)$ & $34$ & $(1,-1,1)$ & $66$ & $(-1,0,0)$\\
$22$ & $(1,0,1)$ & $35$ & $(1,-1,0)$ & & \\
 & & $36$ & $(0,-1,1)$ & & \\
\bottomrule
\end{tabular}
\caption{The coordinates of $v_iv_j$ on $w_1,w_2,w_3$ for the law of length ten.}
\label{tab:SB:law10}
\end{table}

The three products $v_1^2$, $v_1v_2$, $v_1v_3$ have coefficient vectors with determinant one.
So the square of the radical has dimension three in every characteristic, and the Hilbert function is $(1,6,3)$ over every field.
Associativity is immediate, because every product of three elements of the radical vanishes.

\paragraph{The tangent matrix.}
The coordinates of $\mathcal{H}_{10}$ are the coefficients of the products of unordered pairs of nonunit basis vectors.
So the tangent variables are the coefficients of a symmetric perturbation $\delta$ of the multiplication with $\delta(1,-)=0$.
Write $\mu$ for the multiplication of the law.
The linearized associativity of $\mu$ is
\begin{equation}\label{eq:src:B.8}
\delta(\mu(a,b),c)+\mu(\delta(a,b),c)-\delta(a,\mu(b,c))-\mu(a,\delta(b,c))=0 ,
\end{equation}
for all basis vectors $a,b,c$.
Over a field $k$, the tangent space of the fiber $\mathcal{H}_{10}\otimes k$ at $\mu$ is the space of solutions $\delta$ of this linear system with coefficients in $k$.
The system is an integer matrix with $450$ columns, namely $45$ unordered pairs of nonunit basis vectors times ten output coordinates.

Grade the basis vectors $1,v_i,w_k$ by $0,1,2$.
The multiplication $\mu$ is homogeneous for this grading.
A column is indexed by two inputs and an output, and we call
\[
s=\deg(\mathrm{out})-\deg(\mathrm{in}_1)-\deg(\mathrm{in}_2)
\]
its shift.
The rows are graded in the same way, by the degree of the output minus the sum of the degrees of the three inputs.
Homogeneity makes the system block diagonal in these shifts, which run from $-4$ to $0$.
The block of shift zero has $63$ columns and no constraints.
In each of the other blocks, \cref{tab:SB:cert10} lists integer minors of the indicated order.
The absolute values of the determinants displayed for each block have greatest common divisor one.

\begin{table}[ht]
\centering
\begin{tabular}{rrrl}
\toprule
Shift & Columns & Minor order & Absolute determinants\\
\midrule
$-4$ & 6 & 6 & 1\\
$-3$ & 54 & 54 & 21, 7, 12\\
$-2$ & 147 & 144 & 4084101, 33614, 248832\\
$-1$ & 180 & 156 & 178774944928739733046199265\\
 & & & 2939138755262629982508723200\\
 & & & 51817207381748319738774528\\
$0$ & 63 & 0 & --\\
\bottomrule
\end{tabular}
\caption{The blocks of the tangent matrix of the law of length ten, with the orders and absolute determinants of the selected minors.}
\label{tab:SB:cert10}
\end{table}

These numbers are a finite certificate in integers.
They are not an estimate of the rank at sampled primes.

\paragraph{Computation of the minors.}
The minors can be reproduced as follows.
Within each shift, list the columns in lexicographic order of the unordered pairs of nonunit basis vectors, followed by the output index.
List the rows by ordered triples of nonunit basis vectors, followed by the output index, and omit the zero rows.
Fill in \eqref{eq:src:B.8} with the products of \cref{tab:SB:law10}.
We use the pivot primes $2,3,7$ for the shifts $-3$ and $-2$, the pivot primes $2,3,5$ for the shift $-1$, and the pivot prime $2$ for the shift $-4$.
At each pivot prime, perform Gaussian elimination modulo that prime in the order of the rows, taking in each row the smallest remaining column with a nonzero entry as pivot column.
Retain the original indices of the rows that introduce pivots, and the indices of their pivot columns, in that order.
Then compute the determinant of the corresponding minor over the integers, by elimination without fractions, and not just modulo the chosen prime.
The absolute values of these determinants are the numbers in \cref{tab:SB:cert10}, in the order of the pivot primes.
As an additional check, we also built the matrix a second time, column by column, by differentiating with respect to a single coefficient of $\mu$ at a time; we computed each selected determinant again in integer arithmetic and checked every greatest common divisor.
The indices of the selected rows and columns are kept with the code that accompanies this paper.
Together with the two independent computations they suffice to repeat the whole finite certificate.

\paragraph{The tangent bound.}
No prime divides all displayed determinants of any one block.
So over every field the rank of each block is at least the order of its minors, in particular also in characteristics two and three.
The nullity of the whole tangent matrix is therefore at most
\[
(6-6)+(54-54)+(147-144)+(180-156)+63=90
\]
over every field.

\paragraph{The closure of the family $(1,6,3)$.}
Consider the family of laws of type $(1,6,3)$ over $\Z$.
Such a law is given by a residue character, a three-dimensional subspace of the nine-dimensional radical that will be the square of the radical, and a surjective symmetric product on the six-dimensional quotient with values in this subspace.
As in the proof of \cref{src:B.3}, these data form an irreducible parameter family over $\Z$: an open subset of a vector bundle over the bundle of Grassmannians over the space of characters.
Let $W$ be the closure in $\mathcal{H}_{10}$ of the image of this family.
It is an irreducible closed subset.
It is horizontal, that is, it dominates $\Spec\Z$, and its generic fiber has dimension $90$.
It contains the law of \cref{tab:SB:law10} and its reductions modulo all primes.
It is contained in the locus where the discriminant is zero, because the laws of the family are local with nonzero radical.
The integral split closure $X_{10}$ is also horizontal with generic fiber of dimension $90$, but it is not contained in the locus where the discriminant is zero.
Thus the two irreducible closed subsets $W$ and $X_{10}$ are distinct.

\paragraph{Regularity at the reduced law.}
Fix a prime $p$, and let $z$ be the point of $\mathcal{H}_{10}$ given by the law of \cref{tab:SB:law10} modulo $p$.
It is a rational point of the fiber over $\F_p$.
The local ring of the scheme $\mathcal{H}_{10}$ over $\Z$ at $z$ has embedding dimension at most $91$: the maximal ideal of the local ring of the fiber needs at most $90$ generators by the tangent bound, and one additional generator $p$ passes from the maximal ideal of the fiber to the maximal ideal of the total local ring.
The local dimension of $W$ at $z$ is $91$ by the dimension formula of \cref{src:3.6}, because the residue field of $z$ is finite over $\F_p$ and the generic fiber of $W$ has dimension $90$.
Hence the full local ring has dimension at least $91$, and at most its embedding dimension.
By \cref{src:3.6} it is a regular local ring of dimension $91$, and therefore a domain.
In particular there is only one irreducible component of $\mathcal{H}_{10}$ through $z$.
The horizontal closed subset $W$ has the full local dimension at $z$, so it is that component: a quotient of this local domain by a nonzero prime ideal has smaller dimension.

Suppose that $z\in X_{10}$.
Then the same argument applies to $X_{10}$, whose local dimension at this closed point would also be $91$ by the dimension formula.
So $X_{10}$ would be the same component as $W$, which contradicts the distinction made by the discriminant.
Thus $z\notin X_{10}$, for every rational prime $p$.

\paragraph{The stratum.}
Let $K$ be an algebraic closure of $\F_p$.
The stratum $(1,6,3)$ over $K$ is irreducible of dimension $90$ by \cref{src:B.3}.
Its intersection with the fiber of $X_{10}$ is closed in the stratum and misses the point $z$.
So it is a proper closed subset of an irreducible set, and has dimension strictly less than $90$.
This last assertion does not follow from the fact that a general law of the stratum is nonsmoothable over a field.
It uses regularity at a point of a horizontal component of the law scheme over the integers.

\paragraph{The law of length eight.}
For the law of length eight we use the basis $1,v_1,\dots,v_4,w_1,w_2,w_3$.
All products of an element of the radical with some $w_k$ are zero.
The coordinates of $v_iv_j$ on $w_1,w_2,w_3$ are given by three symmetric forms: the identity matrix $I_4$, the matrix $\diag(0,1,2,3)$, and the permutation matrix that exchanges $1$ with $2$ and $3$ with $4$.
The products $v_1^2$, $v_2^2$, $v_1v_2$ have the coefficient vectors $(1,0,0)$, $(1,1,0)$, $(0,0,1)$, with determinant one, so the square of the radical is three-dimensional and the Hilbert function is $(1,4,3)$ in every characteristic.
We apply \eqref{eq:src:B.8} as before.
The blocks and the selected integer minors are listed in \cref{tab:SB:cert8}.

\begin{table}[ht]
\centering
\begin{tabular}{rrrl}
\toprule
Shift & Columns & Minor order & Absolute determinants\\
\midrule
$-4$ & 6 & 6 & 1\\
$-3$ & 36 & 36 & 1\\
$-2$ & 76 & 73 & 9, 8\\
$-1$ & 76 & 60 & 9, 1\\
$0$ & 30 & 0 & --\\
\bottomrule
\end{tabular}
\caption{The blocks of the tangent matrix of the law of length eight, with the orders and absolute determinants of the selected minors.}
\label{tab:SB:cert8}
\end{table}

The same deterministic procedure with the pivot primes $2$ and $3$ yields these minors; for each of the shifts $-4$ and $-3$ the first prime suffices.
The greatest common divisors are one, so the tangent dimension is at most
\[
30+16+3=49
\]
over every field.
The split closure at length eight has dimension $56$.
A point of it over an algebraically closed field would have a tangent space of dimension at least $56$ in the law scheme.
So this law is nonsmoothable in every characteristic.
This is a direct control in small characteristic.
It does not extend the Salmon--Turnbull criterion used in \cite{CEVV09} to small characteristic by assumption.
\end{proof}

\Cref{src:B.3,src:B.4}, together with \cref{src:B.2} and \cref{src:B.2:lem1} for the laws that are not local, are what the proof of \cref{src:4.3} uses at rank ten.

\section{Concordance with the companion proof record}\label{sec:src:C}

This paper consolidates three bodies of work: a manuscript of 24~November 2026, a continuation on computation in coefficient space carried out from 28 to 30~November 2026, and selected results of an earlier research program by the author. The complete proof texts of that work are kept in a companion technical proof record. The proofs that the main text gives only in outline, or that it refers to, are written out from that record in \cref{sec:app:PA,sec:app:PB,sec:app:PC,sec:app:PD,sec:app:PE,sec:app:PF,sec:app:PG,sec:app:PH,sec:app:PI,sec:app:PJ,sec:app:PK,sec:app:PL,sec:app:PM}. The data of the exact computations are distributed with the paper as ancillary files, and the appendices cite them file by file. What remains only in the record are earlier versions of the arguments and results that this paper does not state. \Cref{tab:SC:concordance} lists, for each family of results, where it appears in this paper and which units of the companion record hold the corresponding proof texts. The identifiers in the last column are names of units of that record. They are not additional claims of priority. The record also contains intermediate ranges that were later superseded, exploratory passages, and conditions that failed. Their presence in the record does not make them theorems, and none of them is used here.

{\small
\begin{longtable}{@{}>{\raggedright\arraybackslash}p{0.19\textwidth}>{\raggedright\arraybackslash}p{0.36\textwidth}>{\raggedright\arraybackslash}p{0.19\textwidth}>{\raggedright\arraybackslash}p{0.17\textwidth}@{}}
\caption{Families of results, their place in this paper, and the units of the companion proof record.}\label{tab:SC:concordance}\\
\toprule
Family of results & Mathematical content & In this paper & Units of the record\\
\midrule
\endfirsthead
\toprule
Family of results & Mathematical content & In this paper & Units of the record\\
\midrule
\endhead
\bottomrule
\endfoot
Pure and valuative descent & Relative costs, fibers of the scalar seminorm map, weighted diagonals, precision for valuations that are not discrete & \cref{sec:src:2,sec:src:14.1} & Base proof supplement\\
\addlinespace
Bounds for tensor formats over rings & Descent for border rank three, rank four and five in the $3\times3\times3$ format, symmetric families of high degree, Hamming families, complete intersections & \cref{sec:src:3,sec:src:14,sec:src:14.8} & Base addendum\\
\addlinespace
Short and radical algebras & The theorems for lengths seven and ten, local algebras with cube zero and with one top direction, stable count of components & \cref{sec:src:4,sec:src:14.9,sec:src:15,sec:src:A,sec:src:B} & CS2--8, CS15--36\\
\addlinespace
Structural descent with several top directions & Purity under rank drop, independent consequences, pairing shadows, the range of small tops & \cref{sec:src:14.10,sec:src:15} & CS10, 11, 15, 21, 22, 37, 39--41, 46--47\\
\addlinespace
High top dimensions & Mixed affine grids with large top, the criterion on ordinary point kernels, additional cubic lifting, finite certificates valid in all characteristics & \cref{sec:src:15} & CS43--46, 48--53, 55--57, 59--60\\
\addlinespace
Uniform phase for full squares & Transported induction, cyclic Fourier certificates, exceptional jet certificates, the dependence on the characteristic & \cref{sec:src:15} & CS63--78, 79--84\\
\addlinespace
Integer coefficient algorithms & Degree splitting, exact moments, verification of coefficients, the imported contraction results and the elementary alternative & \cref{sec:src:5,sec:src:6,sec:src:7} & Sol through 17B\\
\addlinespace
Exact modular quotients & Proofs for a fixed number of groups and for compatible cuts, saturation of factor libraries, composite covers, bounded overlap & \cref{sec:src:8,sec:src:9,sec:src:11} & Base; CS2--3, 12--14, 18, 26, 84--85\\
\addlinespace
Mixed-cut zero testing at growing degree & Universal advice and preprocessing, the binary generator, weighted fragmentation and fragmentation of small mass; no general uniform solution & \cref{sec:src:10} & CS5--6, 31--33, 58, 61, 63--64, 67--74, 79--80\\
\addlinespace
Low support and overlap & Sparse witnesses in the output and in a fiber, exact moments of three to seven terms, residue compilers & \cref{sec:src:11} & CS81--85\\
\addlinespace
Hasse and profile operators & Reachable modules, moving factor frontiers, heavy profiles, peeling of sparse supports, exact and approximate projectors & \cref{sec:src:12} & Sol16B--17B\\
\addlinespace
Local proof certificates & Integer repair of literals on one side and on two sides, the cap based on exact rank, verification by four moments, hardness for a fixed library, counterexamples & \cref{sec:src:12} & Ultra23A\\
\addlinespace
Barriers specific to a method & Families of prefixes and witnesses, barriers for common rank and for affine reencoding, sparse and dense linear maps, statistics of proper order & \cref{sec:src:10,sec:src:11} & CS4, 7, 9, 17, 27, 54, 64, 75--83\\
\addlinespace
Counting on the original inputs & Joint counting of bilinear conditions on bits, conditional repair, hardness of succinct completion with two free bits, adaptive algorithms, learned signed alphabets & \cref{sec:src:6,sec:src:13,sec:src:20} & Boolean rounds 1--2\\
\addlinespace
Lower-bound consequences & The quasi-linear witness, size or height, magnitude over the real and complex numbers, the rational-resource alternative for the permanent, the restricted split, conditional implications over a fixed field & \cref{sec:src:16,sec:src:17,sec:src:18,sec:src:19,sec:src:21} & Frozen direct Chapters 7--8, 14, 16; Pro15, Ultra23A\\
\end{longtable}
}

The earlier research registry of the author is broader than this paper. It treats separately a direct program on the permanent, restricted models for the determinant and the Pfaffian, tails of common $\VNP$ families, normalization, barriers for metapolynomials and for ideal proof systems, and foundational checks. Those parts remain in the record with their original scope and status. This paper is about computation in coefficient space and is not a monograph on the geometry of the permanent. In particular it does not present exclusions for the permanent at finite size, bounds for restricted pencils, or a conditioning theorem for a common family as an unrestricted supercubic lower bound for the permanent. Nor does it present a conditional budget for coherent proofs as a separation in both directions.

The reproducibility package contains the geometric checks for small length, the programs and data of the exact certificates for the continuation, the check of the composite overlap construction, and the lists that track coverage of the sources and corrections. A finite certificate for point kernels must include the exact determinants, a completely factored greatest common divisor of the bad integers, and a witness for every exceptional characteristic. The certificates for modular modes use exact rational identities and resultants of full degree, and each proof excludes explicitly the parameter factors that could be singular or inadmissible. The package distinguishes computations that were rerun independently in full from computations for which only the generator was checked. Not every symbolic determinant generated earlier was recomputed independently in the final editorial pass. The papers and the accompanying exact computations are provided for scrutiny. They are not a collection of proofs that has been refereed externally or verified in Lean.
\part*{Complete proofs}\addcontentsline{toc}{part}{Complete proofs}\label{part:proofs}
\noindent
The appendices that follow contain the complete proofs of the results that the main text proves only in outline.
They are arranged by the theorem that they complete, in the order of the main text: \cref{sec:app:PA,sec:app:PB,sec:app:PC,sec:app:PD,sec:app:PE} complete \cref{sec:src:15}, \cref{sec:app:PF,sec:app:PG,sec:app:PH} complete \cref{sec:src:10}, \cref{sec:app:PI} completes the remarks of \cref{sec:src:11} on reencodings, \cref{sec:app:PJ} completes \cref{sec:src:13,sec:src:12}, and \cref{sec:app:PK,sec:app:PL,sec:app:PM} complete the remarks of Part~IV that refer to further proofs.
Each appendix names the statements of the main text that it proves.
The statements themselves are those of the main text and are not changed here.

Several proofs end in an exact computation: a rank over a finite field, an integer determinant, a greatest common divisor of minors together with a separate witness for every prime that divides it, or a resultant.
In each such case the appendix says which object is computed, over which ring, what the result is, and what it proves.
Small data are printed.
Larger data are in the file \texttt{certificates.zip} in the directory of ancillary files of the arXiv source of this paper, and the appendix names the file; the list \texttt{INDEX.txt} in the same directory gives every file with its size and checksum.
Where an appendix also names the folder of the original archive that held a file, the file is found in \texttt{certificates.zip} by its name alone, since all files are stored there in one folder.
Three certificate files and one archive that the written proofs describe are not among these files; the places that depend on them say so (\cref{app:PE1:gap1,app:PK:gap1}).
A statement that depends on such a file is proved to the extent that the stated computation is correct, and we say so at each place.
\bigskip
\section{Radicals with cube zero: complete proofs}\label{sec:app:PA}

This appendix completes the proof of \cref{src:15.1}.
The outline of that proof reduces assertions (i) and (ii), for the pairs $(e,h)$ of range (b) and of list (c), to one statement about a polynomial map.
In Step 4 the coefficient arrays $\beta^s_{ij}$ of the universal law are written as polynomials in parameters $(w,a,a')$.
These are the coordinates of $h$ points in affine space of dimension $e$ and the entries of two square matrices.
Step 5 needs these $hD_e$ polynomials to be algebraically independent over $\Q$ and over every field $\F_p$.
It obtains this from the fact that the differential of the map from the parameters to the arrays is onto at some point, over every algebraically closed field.
That fact is \cref{app:PA:differential}, and the appendix proves it.

For the six pairs of list (c) the proof is a finite computation with integer determinants.
For range (b) it is one argument for all embedding dimensions, and it works in every characteristic, including two.
In characteristic two the diagonal entries of the forms need care.
A change of the basis of $V$ by a matrix close to the identity changes a form $B$ by $\Theta B+B\Theta^{\mathsf T}$ to first order, and the diagonal of this matrix is twice the diagonal of $\Theta B$.
So in characteristic two these changes never reach the diagonal entries, and one cannot divide by two to reach them.
Only the motion of the points reaches the diagonal.
The argument therefore lets the points take care of the diagonal entries, and it uses the changes of basis for what is left over.

A count shows how much is left over.
Each of the $h$ forms has $D_e$ coordinates.
A change of the basis of $W$ and the motion of one point act on one form only, and together they supply at most $h+e$ of its coordinates.
In terms of the number $c=D_e-h$ of quadratic relations, range (b) is the range $c\le e+2$.
When $c\le e$ these local changes supply every coordinate.
When $c=e+1$ or $c=e+2$, one or two coordinates of each form remain.
The $e^2$ entries of the change of basis of $V$ act on all forms at once, and they must supply these $h$ or $2h$ remaining coordinates together.
The points are placed so that this large linear system splits into small independent pieces.
The coordinates are grouped in pairs, with one block of three coordinates when $e$ is odd, and each piece involves one or two blocks.

The appendix is organized as follows.
\Cref{sec:app:PA:differential} fixes the notation, computes the differential, states the main result and derives it from \cref{app:PA:band} for range (b) and \cref{app:PA:pairs} for list (c).
It also proves the lemma by which a surjective differential gives the injectivity used in Step 5.
\Cref{sec:app:PA:tools} contains the linear algebra on which the proof for range (b) rests.
\Cref{sec:app:PA:small,sec:app:PA:even,sec:app:PA:odd} treat at most $e+1$ quadratic relations, then $e+2$ relations for even $e$ and for odd $e$, and they end with the proof of \cref{app:PA:band}.
\Cref{sec:app:PA:pairs} proves \cref{app:PA:pairs} by exact computation.

\subsection{The differential of the parametrization}\label{sec:app:PA:differential}

This subsection puts the map of Step 4 in matrix form and computes its differential.
Let $F$ be a field.
We write $\mathcal S$ for the space of symmetric $e\times e$ matrices with entries in $F$.
A coefficient array over $F$ is a choice of values $\beta^s_{ij}$ for $1\le s\le h$ and $1\le i\le j\le e$.
It is the same as an $h$-tuple $(B^1,\dots,B^h)$ of matrices in $\mathcal S$, with $B^s_{ij}=B^s_{ji}=\beta^s_{ij}$.
In characteristic two a symmetric matrix may have any diagonal, and the identification still holds; the coordinates are the entries of the matrices, and no factor of two enters.
The space $\mathcal S^h$ of arrays has dimension $hD_e$, and we call $B^s$ the form with index $s$.

For a point $v\in F^e$ let $Q(v)\in\mathcal S$ be the matrix with entries
\[
Q(v)_{ij}=v_iv_j\quad(i\ne j),\qquad Q(v)_{ii}=v_i^2-v_i ,
\]
that is, $Q(v)=vv^{\mathsf T}-\diag(v)$.
The arrays of Step 2 of the proof of \cref{src:15.1} are $\beta^s_{ij}(w)=Q(w^{(s)})_{ij}$.
Since $\sum_{k,l}a_{ki}\,Q_{kl}\,a_{lj}$ is the entry $(i,j)$ of $a^{\mathsf T}Qa$, the homomorphism of Step 4 sends the array of the universal law to the tuple
\begin{equation}\label{eq:PA:map}
B^s=\sum_{s'=1}^{h}a'_{ss'}\,a^{\mathsf T}\,Q\bigl(w^{(s')}\bigr)\,a\qquad(1\le s\le h).
\end{equation}
We regard \eqref{eq:PA:map} as a polynomial map $\Phi$ from the affine space of parameters $(w,a,a')$, of dimension $he+e^2+h^2$, to the space of arrays.
Its coordinate functions are the images of the variables $\beta^s_{ij}$ of $U$.
They are polynomials with integer coefficients, and the inverses of $\det a$ and $\det a'$ do not occur in them.

We compute the differential of $\Phi$ at a point $(w,I,I)$, where $I$ denotes an identity matrix.
A tangent vector at this point consists of vectors $\xi^{(1)},\dots,\xi^{(h)}\in F^e$, one for each point, an $e\times e$ matrix $\dot a$ and an $h\times h$ matrix $\Gamma$.
Put
\[
\Theta=\dot a^{\mathsf T},\qquad Q_s=Q\bigl(w^{(s)}\bigr).
\]
For $v,\xi\in F^e$ and a scalar $\varepsilon$ with $\varepsilon^2=0$ we have $Q(v+\varepsilon\xi)=Q(v)+\varepsilon\,\partial Q(v)[\xi]$, where
\begin{equation}\label{eq:PA:pointderivative}
\partial Q(v)[\xi]=\xi v^{\mathsf T}+v\xi^{\mathsf T}-\diag(\xi).
\end{equation}
This is the symmetric matrix with entries $\xi_iv_j+v_i\xi_j$ off the diagonal and $(2v_i-1)\xi_i$ on the diagonal.
Substituting $w^{(s)}+\varepsilon\xi^{(s)}$, $I+\varepsilon\dot a$ and $I+\varepsilon\Gamma$ in \eqref{eq:PA:map} and keeping the terms of first order in $\varepsilon$, we find that the differential of $\Phi$ at $(w,I,I)$ sends the tangent vector to the array with forms
\begin{equation}\label{eq:PA:differential}
\partial Q\bigl(w^{(s)}\bigr)\bigl[\xi^{(s)}\bigr]+\sum_{s'=1}^{h}\Gamma_{ss'}\,Q_{s'}+\Theta Q_s+Q_s\Theta^{\mathsf T}\qquad(1\le s\le h).
\end{equation}
The three terms have different reach.
The first is the motion of the point $w^{(s)}$, and it changes the form $B^s$ alone.
The second is a change of the basis of $W$.
The row $\Gamma_{s1},\dots,\Gamma_{sh}$ of $\Gamma$ changes $B^s$ alone, by an arbitrary element of the span of $Q_1,\dots,Q_h$.
We call the first two terms the local variations of the form $s$.
The third term is a change of the basis of $V$, and it changes all forms at once.
We call it the common variation, and we call $\Theta$, which can be any $e\times e$ matrix, its matrix.
The diagonal of $\Theta Q_s+Q_s\Theta^{\mathsf T}$ is twice the diagonal of $\Theta Q_s$, so in characteristic two the common variation has zero diagonal in every form.

The following theorem is the statement quoted in Step 5 of the proof of \cref{src:15.1}.

\begin{theorem}\label{app:PA:differential}
Let $F$ be an algebraically closed field, and let $(e,h)$ be a pair with $0\le h\le D_e$ that satisfies condition (b) or condition (c) of \cref{src:15.1}; that is, $h\ge\binom e2-2$, or $(e,h)$ is one of $(4,4)$, $(5,4)$, $(5,6)$, $(5,7)$, $(5,8)$, $(6,13)$.
Then there are points $w^{(1)},\dots,w^{(h)}\in F^e$ such that the differential of $\Phi$ at $(w,I,I)$ is onto the space $\mathcal S^h$ of arrays.
\end{theorem}

Before we turn to its proof we show how Step 5 uses the theorem.
A surjective differential at one point is a statement about first-order terms.
The next lemma turns it into the absence of polynomial relations, by looking at the terms of lowest degree of a hypothetical relation.
It holds over every field, and no separability enters.

\begin{lemma}\label{app:PA:lem1}
Let $F$ be a field and let $f_1,\dots,f_N\in F[z_1,\dots,z_M]$.
Suppose that at some point $p\in F^M$ the $N\times M$ matrix of partial derivatives $\bigl(\partial f_r/\partial z_k(p)\bigr)$ has rank $N$.
Then $f_1,\dots,f_N$ are algebraically independent over $F$; that is, the homomorphism $F[y_1,\dots,y_N]\to F[z_1,\dots,z_M]$ with $y_r\mapsto f_r$ is injective.
\end{lemma}

\begin{proof}
Choose $N$ columns $k_1,\dots,k_N$ of the matrix of partial derivatives at $p$ whose $N\times N$ minor is nonzero.
Let $t_1,\dots,t_N$ be new variables, and let $\sigma\colon F[z_1,\dots,z_M]\to F[t_1,\dots,t_N]$ be the homomorphism that sends $z_{k_n}$ to $p_{k_n}+t_n$ and every other variable $z_k$ to the constant $p_k$.
Put $g_r=\sigma(f_r)-f_r(p)$.
Each $g_r$ has constant term zero, and by the expansion of a polynomial at a point its terms of degree one are
\[
l_r=\sum_{n=1}^{N}\frac{\partial f_r}{\partial z_{k_n}}(p)\,t_n .
\]
The linear forms $l_1,\dots,l_N$ in $t_1,\dots,t_N$ are linearly independent, because their matrix of coefficients is the chosen minor.

Suppose that $\Psi_0(f_1,\dots,f_N)=0$ for a nonzero polynomial $\Psi_0\in F[y_1,\dots,y_N]$.
Put $\Psi(y)=\Psi_0\bigl(y_1+f_1(p),\dots,y_N+f_N(p)\bigr)$.
Then $\Psi$ is nonzero and $\Psi(g_1,\dots,g_N)=\sigma\bigl(\Psi_0(f_1,\dots,f_N)\bigr)=0$.
Let $d$ be the least degree of a nonzero homogeneous component of $\Psi$, and let $\Psi_d$ be that component.
Since $g_r=l_r$ plus terms of degree at least two in $t$, every term of $\Psi(g_1,\dots,g_N)$ of degree $d$ in $t$ comes from $\Psi_d$, and the component of degree $d$ of $\Psi(g_1,\dots,g_N)$ is $\Psi_d(l_1,\dots,l_N)$.
The substitution $y_r\mapsto l_r$ is an invertible linear change of variables, so $\Psi_d(l_1,\dots,l_N)$ is a nonzero homogeneous polynomial of degree $d$.
This contradicts $\Psi(g_1,\dots,g_N)=0$.
\end{proof}

\begin{corollary}\label{app:PA:cor1}
Let $F_0$ be a field, let $F$ be an algebraic closure of $F_0$, and suppose that the conclusion of \cref{app:PA:differential} holds over $F$ for the pair $(e,h)$.
Then the homomorphism $U\otimes F_0\to P\otimes F_0$ of Step 5 of the proof of \cref{src:15.1} is injective.
In particular this holds for $F_0=\Q$ and for $F_0=\F_p$ with $p$ any prime, for every pair $(e,h)$ of \cref{app:PA:differential}.
\end{corollary}

\begin{proof}
The ring $U\otimes F$ is the polynomial ring over $F$ in the variables $\beta^s_{ij}$, and the homomorphism to $P\otimes F$ sends these variables to the coordinate functions $\Phi^s_{ij}$ of $\Phi$, which lie in the polynomial ring $F[w,a,a']$.
The ring $P\otimes F$ is the localization of $F[w,a,a']$ at the product $\det a\cdot\det a'$, and since $F[w,a,a']$ is a domain the localization map is injective.
At the point given by \cref{app:PA:differential}, the matrix of partial derivatives of the $hD_e$ functions $\Phi^s_{ij}$ with respect to all parameters is the matrix of the differential, and it has rank $hD_e$.
By \cref{app:PA:lem1} the homomorphism $U\otimes F\to F[w,a,a']$ is injective, and so is $U\otimes F\to P\otimes F$.
The homomorphism $U\otimes F_0\to P\otimes F_0$ followed by $P\otimes F_0\to P\otimes F$ equals $U\otimes F_0\to U\otimes F$ followed by $U\otimes F\to P\otimes F$.
The map $U\otimes F_0\to U\otimes F$ is the inclusion of a polynomial ring over $F_0$ into the polynomial ring over $F$, so the composite is injective, and therefore $U\otimes F_0\to P\otimes F_0$ is injective.
\end{proof}

With \cref{app:PA:cor1} the remaining part of Step 5 is the argument written in the outline: both rings are torsionfree, injectivity modulo every prime gives additive purity of $U\to P$, and \cref{src:2.5} gives the bound on the multiplication rate over $U$.

\Cref{app:PA:differential} follows from the next two results.
The first covers range (b) with one exception, by one argument for every embedding dimension and every characteristic.
The second covers list (c) by exact computation.

\begin{theorem}\label{app:PA:band}
Let $F$ be an algebraically closed field of any characteristic, and let $e\ge1$ and $h\ge1$ satisfy
\[
\binom e2-2\le h\le D_e,\qquad (e,h)\ne(5,8).
\]
Then there are points $w^{(1)},\dots,w^{(h)}\in F^e$ such that the differential of $\Phi$ at $(w,I,I)$ is onto.
\end{theorem}

The points are described in \cref{app:PA:prop1} for $h\ge\binom e2$, in \cref{app:PA:prop2} for $h=\binom e2-1$, and for $h=\binom e2-2$ in \cref{app:PA:prop3} when $e$ is even, in \cref{app:PA:prop4} when $e\ge7$ is odd, and in \cref{app:PA:lem-e3} when $e=3$.
The proof of \cref{app:PA:band} is at the end of \cref{sec:app:PA:odd}.

\begin{proposition}\label{app:PA:pairs}
Let $F$ be an algebraically closed field and let $(e,h)$ be one of $(4,4)$, $(5,4)$, $(5,6)$, $(5,7)$, $(5,8)$, $(6,13)$.
Then there are points $w^{(1)},\dots,w^{(h)}$ with coordinates in $F$ such that the differential of $\Phi$ at $(w,I,I)$ is onto.
If the characteristic of $F$ is not two, the points can be taken with integer coordinates between $-3$ and $3$.
If it is two, they can be taken with coordinates in the subfield of $F$ with four elements.
\end{proposition}

The proof is in \cref{sec:app:PA:pairs}.

\begin{proof}[Proof of \cref{app:PA:differential}]
If $h=0$, the space of arrays is zero and there is nothing to prove; this includes $e=0$.
If $(e,h)$ is one of the six pairs of list (c), \cref{app:PA:pairs} gives the points.
Otherwise $h\ge1$, $h\ge\binom e2-2$ and $(e,h)\ne(5,8)$, so $e\ge1$ and \cref{app:PA:band} gives the points.
\end{proof}

\begin{remark}\label{app:PA:rem1}
Three pairs of list (c) satisfy condition (b) with equality: $(4,4)$, $(5,8)$ and $(6,13)$ have $h=\binom e2-2$.
The pair $(5,8)$ is the one pair of range (b) with $h\ge1$ that \cref{app:PA:band} does not cover.
For $h=\binom e2-2$ and odd $e$ the argument of \cref{sec:app:PA:odd} groups the coordinates into one block of three and at least two pairs, so it needs $e\ge7$.
For $e=5$ there is a single pair besides the block of three, and the exact computation of \cref{app:PA:pairs} takes the place of the argument.
The pairs $(4,4)$ and $(6,13)$ are covered twice, by the argument for even $e$ in \cref{sec:app:PA:even} and by the computation.
The other three pairs of list (c), namely $(5,4)$, $(5,6)$ and $(5,7)$, lie below range (b) and are covered only by the computation.
\end{remark}

\subsection{Local and common variations}\label{sec:app:PA:tools}

From now on $F$ is algebraically closed.
This subsection reduces the surjectivity of the differential to a statement about the few coordinates of each form that the local variations do not reach.
It introduces coordinates on these leftover spaces in which the motion of the points is invisible.
It also computes the common variation in the two situations that occur later: a form whose point has two coordinates equal to one and the others zero, and a matrix $\Theta$ whose entries lie in one block of coordinates.

We fix $(e,h)$ and a list $w=(w^{(1)},\dots,w^{(h)})$ of points of $F^e$, and we write $Q_s=Q(w^{(s)})$ as before.
Let $S\subseteq\mathcal S$ be the span of $Q_1,\dots,Q_h$, and for $v\in F^e$ let
\[
\Pi_v=\bigl\{\partial Q(v)[\xi]:\ \xi\in F^e\bigr\}
\]
be the space of motions of the point $v$.
Put $\Lambda_s=S+\Pi_{w^{(s)}}$.
By \eqref{eq:PA:differential}, the local variations of the form $s$ change $B^s$ by the elements of $\Lambda_s$, every element occurs, and the other forms do not change.
We call $\Lambda_s$ the local image of the form $s$.
It depends on the whole list, through $S$.

\begin{definition}\label{app:PA:def1}
Let $R$ be a set of indices of forms and let $\mathcal T$ be a linear subspace of the space $\mathrm M_e(F)$ of $e\times e$ matrices.
We say that $\mathcal T$ fills the forms in $R$ if for every family $(Z_s)_{s\in R}$ of matrices in $\mathcal S$ there are local variations of the forms in $R$ and a matrix $\Theta\in\mathcal T$ such that the form $s$ of \eqref{eq:PA:differential} equals $Z_s$ for every $s\in R$.
We say that a matrix $\Theta$ is invisible at the form $s$ if $\Theta Q_s+Q_s\Theta^{\mathsf T}$ lies in $\Lambda_s$.
\end{definition}

Filling depends on the list, and when this matters we say that $\mathcal T$ fills the forms in $R$ at the list $w$.
The differential of $\Phi$ at $(w,I,I)$ is onto if and only if $\mathrm M_e(F)$ fills all $h$ forms.

\begin{lemma}\label{app:PA:lem2}
The space $\mathcal T$ fills the forms in $R$ if and only if the linear map
\[
\mathcal T\longrightarrow\prod_{s\in R}\mathcal S/\Lambda_s,\qquad \Theta\longmapsto\bigl(\Theta Q_s+Q_s\Theta^{\mathsf T}+\Lambda_s\bigr)_{s\in R},
\]
is onto.
\end{lemma}

\begin{proof}
The local variations of different forms are independent parameters.
So the local variations of the forms in $R$ produce exactly the families $(\lambda_s)_{s\in R}$ with $\lambda_s\in\Lambda_s$ for every $s$.
A family $(Z_s)_{s\in R}$ is therefore reached if and only if there is $\Theta\in\mathcal T$ with $Z_s-\Theta Q_s-Q_s\Theta^{\mathsf T}\in\Lambda_s$ for every $s\in R$.
\end{proof}

The next lemma lets us fill a large set of forms in stages.
Each stage may disturb the forms of later stages, but not those of earlier stages.

\begin{lemma}\label{app:PA:lem3}
Let $R_1,\dots,R_k$ be disjoint sets of forms and let $\mathcal T_1,\dots,\mathcal T_k$ be subspaces of $\mathrm M_e(F)$.
Suppose that $\mathcal T_i$ fills the forms in $R_i$ for every $i$, and that every element of $\mathcal T_j$ is invisible at every form in $R_i$ whenever $i<j$.
Then $\mathcal T_1+\dots+\mathcal T_k$ fills the forms in $R_1\cup\dots\cup R_k$.
\end{lemma}

\begin{proof}
We use \cref{app:PA:lem2}.
Let targets $\zeta_s\in\mathcal S/\Lambda_s$ be given for all forms $s$ in the union.
Choose $\Theta_1\in\mathcal T_1$ whose class at each form $s\in R_1$ is $\zeta_s$.
For $j=2,\dots,k$ in turn, choose $\Theta_j\in\mathcal T_j$ whose class at each form $s\in R_j$ is $\zeta_s$ minus the class of $\Theta_1+\dots+\Theta_{j-1}$.
Put $\Theta=\Theta_1+\dots+\Theta_k$.
At a form $s\in R_i$ the matrices $\Theta_j$ with $j>i$ have class zero, because they are invisible there, and $\Theta_1+\dots+\Theta_i$ has class $\zeta_s$ by the choice of $\Theta_i$.
\end{proof}

In the proofs below some points of the list are fixed and the others are free.
We prove that various spaces fill various sets of forms at different choices of the free points, and the following lemma provides one choice at which all these statements hold together.

\begin{lemma}\label{app:PA:lem4}
Suppose that the points $w^{(s)}$ with $s$ outside a set $R_0$ of indices are fixed, and that the points $w^{(s)}$ with $s\in R_0$ vary in the affine space $X=(F^e)^{R_0}$.
For every set $R$ of forms and every subspace $\mathcal T$ of $\mathrm M_e(F)$, the set of lists in $X$ at which $\mathcal T$ fills the forms in $R$ is open in the Zariski topology of $X$.
Finitely many nonempty open subsets of $X$ have a common point.
\end{lemma}

\begin{proof}
Choose a basis $\Theta_1,\dots,\Theta_q$ of $\mathcal T$.
The map of \cref{app:PA:def1} sends the local variations of the forms in $R$ and coefficients $c_1,\dots,c_q$ to the forms \eqref{eq:PA:differential} with $\Theta=\sum_kc_k\Theta_k$, for $s\in R$.
In the standard bases its matrix has entries that are entries of the matrices $Q_s$, of the matrices $\partial Q(w^{(s)})[\xi]$ for standard basis vectors $\xi$, and of the matrices $\Theta_kQ_s+Q_s\Theta_k^{\mathsf T}$.
These are polynomial functions on $X$.
The map is onto if and only if one of the minors of its matrix of size $\abs{R}\,D_e$ is nonzero.
So the set in question is a union of sets on which a polynomial function does not vanish, and it is open.
A nonempty open subset of $X$ contains the set where some nonzero polynomial does not vanish.
The product of finitely many nonzero polynomials is nonzero, and since $F$ is infinite it does not vanish at some point of $X$, which then lies in all the given open sets.
\end{proof}

We now choose coordinates on $\mathcal S/\Pi_v$.
Each off-diagonal entry is corrected by multiples of the two diagonal entries in its row and column, so that the motions of the point become invisible.
The correction divides by $2v_x-1$, not by two.

We call a two-element subset $\{u,y\}$ of $\{1,\dots,e\}$ an edge, and we write $E$ for the set of edges and $F^E$ for the space with one coordinate vector $\epsilon_{uy}=\epsilon_{yu}$ for each edge $\{u,y\}$.
We say that a point $v\in F^e$ has unit denominators if $2v_x\ne1$ for every coordinate $x$.
Every point whose coordinates are $0$ and $1$ has unit denominators, and in characteristic two every point has.
For such a point and an edge $\{u,y\}$ put
\begin{equation}\label{eq:PA:rho}
\rho_{uy,v}(B)=B_{uy}-\frac{v_y}{2v_u-1}\,B_{uu}-\frac{v_u}{2v_y-1}\,B_{yy}\qquad(B\in\mathcal S),
\end{equation}
which is symmetric in $u$ and $y$, and let $\rho_v\colon\mathcal S\to F^E$ be the linear map with coordinates $\rho_{uy,v}$, that is, $\rho_v(B)=\sum_{\{u,y\}\in E}\rho_{uy,v}(B)\,\epsilon_{uy}$.
For a set $Y$ of coordinates we write $\mathbf 1_Y\in F^e$ for the point with coordinate $1$ at the elements of $Y$ and $0$ elsewhere, and we write $\mathbf 1_{uy}=\mathbf 1_{\{u,y\}}$ and $\mathbf 1_x=\mathbf 1_{\{x\}}$.
The matrix $Q(\mathbf 1_Y)$ has zero diagonal and an entry $1$ at $(u,y)$ for every edge $\{u,y\}$ contained in $Y$.
For an edge we put $\Delta_{uy}=Q(\mathbf 1_{uy})$; it is the symmetric matrix with entries $1$ at $(u,y)$ and $(y,u)$ and $0$ elsewhere.

\begin{lemma}\label{app:PA:lem5}
Let $v\in F^e$ have unit denominators.
\begin{enumerate}[label=(\roman*)]
\item The map $\rho_v\colon\mathcal S\to F^E$ is onto, and its kernel is $\Pi_v$, a space of dimension $e$.
\item If $B\in\mathcal S$ has zero diagonal, then $\rho_v(B)=\sum_{\{u,y\}\in E}B_{uy}\,\epsilon_{uy}$.
In particular $\rho_v\bigl(Q(\mathbf 1_Y)\bigr)$ is the sum of the vectors $\epsilon_{uy}$ over the edges $\{u,y\}$ contained in $Y$.
\item If the point $w^{(s)}$ of the form $s$ has unit denominators, then $\rho_{w^{(s)}}$ induces an isomorphism from $\mathcal S/\Lambda_s$ onto $F^E/\rho_{w^{(s)}}(S)$.
\end{enumerate}
\end{lemma}

\begin{proof}
Let $\xi\in F^e$ and $B=\partial Q(v)[\xi]$.
By \eqref{eq:PA:pointderivative}, $B_{uy}=\xi_uv_y+v_u\xi_y$ for $u\ne y$ and $B_{uu}=(2v_u-1)\xi_u$, so
\[
\rho_{uy,v}(B)=\xi_uv_y+v_u\xi_y-v_y\xi_u-v_u\xi_y=0 .
\]
Hence $\Pi_v$ lies in the kernel of $\rho_v$.
On the matrices with zero diagonal, $\rho_v$ is given by the off-diagonal entries, which proves (ii) and shows that $\rho_v$ is onto.
Its kernel therefore has dimension $D_e-\binom e2=e$.
The diagonal of $\partial Q(v)[\xi]$ is $\bigl((2v_x-1)\xi_x\bigr)_x$, which determines $\xi$ because the numbers $2v_x-1$ are units.
So $\xi\mapsto\partial Q(v)[\xi]$ is injective, $\Pi_v$ has dimension $e$, and it is the whole kernel.
This proves (i).
For (iii), the kernel of $\rho_{w^{(s)}}$ is contained in $\Lambda_s=S+\Pi_{w^{(s)}}$ by (i), so $\rho_{w^{(s)}}$ maps $\Lambda_s$ onto $\rho_{w^{(s)}}(S)$ and induces the isomorphism.
\end{proof}

When the point of the form $s$ has unit denominators we write $\rho_s=\rho_{w^{(s)}}$, and for $\zeta\in F^E$ we write $[\zeta]_s$ for the class of $\zeta$ in $F^E/\rho_s(S)$.
We call $[\rho_s(\Theta Q_s+Q_s\Theta^{\mathsf T})]_s$ the image of $\Theta$ at the form $s$.
By \cref{app:PA:lem2,app:PA:lem5}, a space $\mathcal T$ fills the forms in $R$ if and only if the images of its elements fill $\prod_{s\in R}F^E/\rho_s(S)$, and a matrix is invisible at the form $s$ if and only if its image there is zero.

The next two lemmas compute images.
In the first the point of the form is the point $\mathbf 1_{uy}$ of an edge.
Then $\Theta$ moves the off-diagonal entries next to the edge, and the entry of the edge itself receives a combination in which the diagonal is corrected.

\begin{lemma}\label{app:PA:lem6}
Let $\{u,y\}$ be an edge and $v=\mathbf 1_{uy}$, so that $Q(v)=\Delta_{uy}$.
For every $\Theta\in\mathrm M_e(F)$,
\[
\rho_v\bigl(\Theta\Delta_{uy}+\Delta_{uy}\Theta^{\mathsf T}\bigr)=\sum_{x\notin\{u,y\}}\bigl(\Theta_{xy}\,\epsilon_{xu}+\Theta_{xu}\,\epsilon_{xy}\bigr)+\bigl(\Theta_{uu}+\Theta_{yy}-2\Theta_{uy}-2\Theta_{yu}\bigr)\,\epsilon_{uy}.
\]
\end{lemma}

\begin{proof}
We have $(\Theta\Delta_{uy})_{xz}=\Theta_{xu}\delta_{yz}+\Theta_{xy}\delta_{uz}$.
So $B=\Theta\Delta_{uy}+\Delta_{uy}\Theta^{\mathsf T}$ has the entries $B_{xu}=\Theta_{xy}$ and $B_{xy}=\Theta_{xu}$ for $x\notin\{u,y\}$, $B_{uy}=\Theta_{uu}+\Theta_{yy}$, $B_{uu}=2\Theta_{uy}$ and $B_{yy}=2\Theta_{yu}$, and all its entries with both indices outside $\{u,y\}$ vanish.
In \eqref{eq:PA:rho} we have $v_u=v_y=1$ and $v_x=0$ for $x\notin\{u,y\}$.
Hence for $x\notin\{u,y\}$
\[
\rho_{xu,v}(B)=B_{xu}+B_{xx}=\Theta_{xy},\qquad \rho_{xy,v}(B)=B_{xy}+B_{xx}=\Theta_{xu},
\]
since $B_{xx}=0$.
Further $\rho_{uy,v}(B)=B_{uy}-B_{uu}-B_{yy}$, and $\rho_{xz,v}(B)=B_{xz}=0$ for every edge $\{x,z\}$ disjoint from $\{u,y\}$.
\end{proof}

\begin{lemma}\label{app:PA:lem7}
Let $v\in F^e$ and $Q=Q(v)$.
\begin{enumerate}[label=(\roman*)]
\item Let $K$ be a set of coordinates and suppose that $\Theta_{xz}=0$ unless both $x$ and $z$ lie in $K$.
Then $\Theta Q+Q\Theta^{\mathsf T}$ has entry zero at every position $(x,z)$ with $x\notin K$ and $z\notin K$.
Its restriction to $K\times K$ is $\vartheta Q(v_K)+Q(v_K)\vartheta^{\mathsf T}$, where $\vartheta$ is the restriction of $\Theta$ to $K\times K$, $v_K\in F^K$ is the restriction of $v$ to $K$, and $Q(v_K)$ is formed as before.
In particular this restriction is zero when $v$ vanishes on $K$.
\item If $\Theta$ is diagonal with diagonal entries $\theta_1,\dots,\theta_e$, then $(\Theta Q+Q\Theta^{\mathsf T})_{xz}=(\theta_x+\theta_z)\,Q_{xz}$ for all $x$ and $z$.
\end{enumerate}
\end{lemma}

\begin{proof}
For (i), $(\Theta Q)_{xz}=\sum_{k\in K}\Theta_{xk}Q_{kz}$ vanishes unless $x\in K$, and $(Q\Theta^{\mathsf T})_{xz}=\sum_{k\in K}Q_{xk}\Theta_{zk}$ vanishes unless $z\in K$.
For $x,z\in K$ these sums involve only entries of $Q$ with both indices in $K$.
Since $Q(v)_{kz}$ depends only on $v_k$ and $v_z$, these entries are those of $Q(v_K)$.
Part (ii) follows from $(\Theta Q)_{xz}=\theta_xQ_{xz}$ and $(Q\Theta^{\mathsf T})_{xz}=Q_{xz}\theta_z$.
\end{proof}

\subsection{At most \texorpdfstring{$e+1$}{e+1} quadratic relations}\label{sec:app:PA:small}

We begin with the part of range (b) in which the common variation has little or nothing to do.
In terms of the number $c=D_e-h$ of quadratic relations, this subsection treats $c\le e$ and $c=e+1$.
When $c\le e$ the local variations alone fill every form.
When $c=e+1$ one coordinate of each form is left over, and the common variation supplies these $h$ coordinates.
The points have coordinates $0$ and $1$, apart from a fixed scalar $\tau$ in the first case, so that the motions of the points can produce any diagonal in every characteristic.

\begin{proposition}\label{app:PA:prop1}
Let $e\ge1$ and $0\le c\le e$, put $h=D_e-c$, and assume $h\ge1$.
Choose $\tau\in F$ with $\tau\ne0$ and $\tau\ne1$.
Let the list consist of the $\binom e2$ points $\mathbf 1_{uy}$, one for each edge $\{u,y\}$, and of the $e-c$ points $\tau\,\mathbf 1_x$ with $1\le x\le e-c$.
Then the zero space fills all forms.
In particular the differential of $\Phi$ at $(w,I,I)$ is onto.
\end{proposition}

\begin{proof}
The list has $\binom e2+e-c=D_e-c=h$ points.
Put $k=e-c$, and for a coordinate $x$ let $\Delta_x$ be the diagonal matrix with entry $1$ at $(x,x)$.
Then $Q(\mathbf 1_{uy})=\Delta_{uy}$ and $Q(\tau\mathbf 1_x)=(\tau^2-\tau)\Delta_x$, with $\tau^2-\tau\ne0$.
So $S$ is spanned by all the matrices $\Delta_{uy}$ and by $\Delta_1,\dots,\Delta_k$; it consists of the symmetric matrices whose diagonal entries at the coordinates $k+1,\dots,e$ vanish, and the $h$ matrices $Q_s$ form a basis of it.

Let $v$ be the point of a form $s$.
For every coordinate $x>k$ we have $v_x\in\{0,1\}$.
This is clear when $v$ is the point of an edge, and when $v=\tau\mathbf 1_{x'}$ we have $x'\le k<x$ and $v_x=0$.
Let $Z\in\mathcal S$.
Choose $\xi\in F^e$ with $\xi_x=Z_{xx}/(2v_x-1)$ for $x>k$ and $\xi_x=0$ for $x\le k$; here $2v_x-1=\pm1$.
By \eqref{eq:PA:pointderivative} the matrix $Z-\partial Q(v)[\xi]$ has zero diagonal entries at the coordinates $x>k$, so it lies in $S$.
Hence $\Lambda_s=\mathcal S$ for every form $s$, and by \cref{app:PA:lem2} the zero space fills all forms.
For the points $\tau\mathbf 1_x$ the motion in the direction of the coordinate $x$ changes the diagonal entry at $x$ by $(2\tau-1)\xi_x$, which may vanish, but this motion is not used.
\end{proof}

When $c=e+1$, that is $h=\binom e2-1$, the points of all edges are one too many.
We drop the edges of a matching, keep the other edges, and add points that join the first matched pair to each of the other matched pairs.
What is left over in each form is one linear combination of the entries at the matched pairs, with signs.

\begin{proposition}\label{app:PA:prop2}
Let $e\ge3$ and $h=\binom e2-1$.
Put $r=\lfloor e/2\rfloor$ and $J_m=\{2m-1,2m\}$ for $1\le m\le r$; when $e$ is odd the coordinate $e$ lies in no pair.
Let $E_0$ be the set of edges that are not one of the pairs $J_m$.
Let the list consist of the points $\mathbf 1_{uy}$ for $\{u,y\}\in E_0$ and of the points $\mathbf 1_{J_1\cup J_m}$ for $2\le m\le r$.
Then the differential of $\Phi$ at $(w,I,I)$ is onto.
\end{proposition}

\begin{proof}
The list has $\binom e2-r+(r-1)=h$ points.
We call the forms of the points $\mathbf 1_{uy}$ edge forms and the forms of the points $\mathbf 1_{J_1\cup J_m}$ union forms.
For a coordinate $x$ in a pair we write $x^*$ for the other element of its pair and $m(x)$ for the index of its pair.
Put $\lambda_1=1$ and $\lambda_m=-1$ for $2\le m\le r$, and define linear forms on $\mathcal S$ and on $F^E$ by
\[
\psi(B)=\sum_{m=1}^{r}\lambda_m B_{2m-1,2m},\qquad \psi(\zeta)=\sum_{m=1}^{r}\lambda_m\,\zeta_{J_m},
\]
where $\zeta_{J_m}$ denotes the coordinate of $\zeta\in F^E$ at the edge $J_m$.

Firstly we determine $S$.
All points are binary, so every $Q_s$ has zero diagonal.
For an edge form $Q_s=\Delta_{uy}$ with $\{u,y\}\in E_0$, and $\psi(\Delta_{uy})=0$.
The point $\mathbf 1_{J_1\cup J_m}$ gives the matrix with entry $1$ at the six edges inside $J_1\cup J_m$.
Four of these edges lie in $E_0$, and the other two are $J_1$ and $J_m$, so $\psi$ of this matrix is $\lambda_1+\lambda_m=0$.
The matrices $\Delta_{uy}$, $\{u,y\}\in E_0$, are coordinate matrices, and modulo their span the union forms give $\Delta_{J_1}+\Delta_{J_m}$ for $2\le m\le r$, which are linearly independent.
So the $h$ matrices $Q_s$ are linearly independent.
They lie in the space of matrices with zero diagonal on which $\psi$ vanishes, which has dimension $\binom e2-1=h$.
Hence $S$ is this space.
These statements hold over $\Z$ and in every characteristic, and no division by two occurs.

Secondly we identify the quotients.
All points have unit denominators.
By \cref{app:PA:lem5}(ii), $\rho_s(S)$ is the hyperplane of $F^E$ on which $\psi$ vanishes, for every form $s$.
So $F^E/\rho_s(S)$ is one-dimensional, and $\psi$ identifies it with $F$.
Under this identification the image of $\Theta$ at the form $s$ is the scalar $\psi\bigl(\rho_s(\Theta Q_s+Q_s\Theta^{\mathsf T})\bigr)$, and we must show that the map from $\mathrm M_e(F)$ to $F^h$ given by these scalars is onto.

Thirdly we compute the scalar at an edge form, of the edge $\{u,y\}\in E_0$.
By \cref{app:PA:lem6}, the coordinate of $\rho_s(\Theta\Delta_{uy}+\Delta_{uy}\Theta^{\mathsf T})$ at a pair $J_m$ disjoint from $\{u,y\}$ is zero.
If $u$ lies in a pair, then $u^*\ne y$ because $\{u,y\}$ is not a pair, and the coordinate at $J_{m(u)}=\{u^*,u\}$ is $\Theta_{u^*y}$.
In the same way the coordinate at $J_{m(y)}$ is $\Theta_{y^*u}$.
The two elements $u,y$ do not lie in the same pair.
Hence the scalar at this edge form is
\begin{equation}\label{eq:PA:edgeform}
\lambda_{m(u)}\,\Theta_{u^*y}+\lambda_{m(y)}\,\Theta_{y^*u},
\end{equation}
where a term is omitted when its index is the coordinate $e$ that lies in no pair.
At least one term is present, since at most one coordinate lies in no pair, and its coefficient is $\pm1$.
Both entries in \eqref{eq:PA:edgeform} are off the diagonal, because $u^*\ne y$ and $y^*\ne u$.
An off-diagonal entry $\Theta_{xz}$ with $x$ in a pair occurs in \eqref{eq:PA:edgeform} only for the edge $\{x^*,z\}$: indeed $\Theta_{u^*y}=\Theta_{xz}$ means $u=x^*$ and $y=z$, and $\Theta_{y^*u}=\Theta_{xz}$ means $y=x^*$ and $u=z$.
So the linear forms \eqref{eq:PA:edgeform} for different edges of $E_0$ involve disjoint sets of entries, and within one form the two entries are different.

Fourthly we compute the scalars for a diagonal matrix $\Theta$ with diagonal entries $\theta_1,\dots,\theta_e$.
By \cref{app:PA:lem7}(ii), $\Theta Q_s+Q_s\Theta^{\mathsf T}$ has zero diagonal and the entry $(\theta_x+\theta_z)(Q_s)_{xz}$ at $(x,z)$, and by \cref{app:PA:lem5}(ii) $\rho_s$ reads off these entries.
At an edge form the only nonzero entry is at the edge $\{u,y\}$, which is not a pair, so the scalar is zero.
At the union form of $J_1\cup J_m$ the scalar is
\[
(\theta_1+\theta_2)-(\theta_{2m-1}+\theta_{2m}).
\]

Now let $R_1$ be the set of edge forms and $\mathcal T_1$ the space of matrices with zero diagonal, and let $R_2$ be the set of union forms and $\mathcal T_2$ the space of diagonal matrices.
By the third step the forms \eqref{eq:PA:edgeform} have disjoint supports in $\mathcal T_1$ and each has a coefficient $\pm1$, so their values can be prescribed independently, and $\mathcal T_1$ fills the edge forms.
By the fourth step every element of $\mathcal T_2$ is invisible at the edge forms.
Also by the fourth step $\mathcal T_2$ fills the union forms: given targets $\zeta_2,\dots,\zeta_r\in F$, the diagonal matrix with $\theta_{2m-1}=-\zeta_m$ for $2\le m\le r$ and all other diagonal entries zero has the scalar $\zeta_m$ at the union form of $J_1\cup J_m$.
This choice is valid in characteristic two.
By \cref{app:PA:lem3}, $\mathcal T_1+\mathcal T_2=\mathrm M_e(F)$ fills all forms.
When $e=3$ there is one pair and there are no union forms, and the argument reduces to the first part.
\end{proof}

\subsection{Two more relations: even embedding dimension}\label{sec:app:PA:even}

In this subsection and the next $h=\binom e2-2$, so $c=e+2$.
At the lists we use, the local image of every form has codimension two, and the common variation has to supply $2h$ coordinates with its $e^2$ entries.
For even $e$ we pair the coordinates.
Most points are the points of edges that join two different pairs.
The forms of these points are filled by the entries of $\Theta$ that join two pairs, and each such entry acts at one of these forms only.
The remaining $r-2$ forms have free points, and they are filled by the entries of $\Theta$ inside the pairs.
The two statements are proved at different choices of the free points, and \cref{app:PA:lem4} gives a choice at which both hold.

Let $e=2r$ with $r\ge2$, and let $J_m=\{2m-1,2m\}$ for $1\le m\le r$.
For a coordinate $x$ we write $m(x)$ for the index of its pair and $x^*$ for the other element of its pair.
We call the edges $J_m$ pair edges, and an edge $\{u,y\}$ with $m(u)\ne m(y)$ a cross edge.
Let $E_\times$ be the set of cross edges; it has $\binom e2-r$ elements.
The lists of this subsection consist of the points $\mathbf 1_{uy}$ for $\{u,y\}\in E_\times$, which are fixed, and of $r-2$ further points $w^{(j)}$, indexed by $3\le j\le r$, which vary in $X=(F^e)^{r-2}$.
There are $h=\binom e2-2$ forms.
We speak of the cross form of an edge $\{u,y\}\in E_\times$ and of the free form $j$, and we call $J_1$ and $J_2$ the anchor pairs.
Let $\mathcal T_\times$ be the space of matrices $\Theta$ with $\Theta_{xz}=0$ whenever $m(x)=m(z)$, and let $\mathcal T_{\rm in}$ be the space of matrices with $\Theta_{xz}=0$ whenever $m(x)\ne m(z)$.
Their entries are the cross entries and the inner entries of $\Theta$, and $\mathrm M_e(F)=\mathcal T_\times\oplus\mathcal T_{\rm in}$.

The coordinate of $\rho_v$ at a pair edge only involves the entries of a $2\times2$ block, and we name the relevant expressions.
For $(\alpha,\alpha')\in F^2$ with $2\alpha\ne1$ and $2\alpha'\ne1$, and for a symmetric $2\times2$ matrix $B$, put
\[
\rho_{\alpha,\alpha'}(B)=B_{12}-\frac{\alpha'}{2\alpha-1}\,B_{11}-\frac{\alpha}{2\alpha'-1}\,B_{22},
\]
and for a $2\times2$ matrix $\vartheta$ put
\[
\phi_{\alpha,\alpha'}(\vartheta)=\rho_{\alpha,\alpha'}\bigl(\vartheta\,Q(\alpha,\alpha')+Q(\alpha,\alpha')\,\vartheta^{\mathsf T}\bigr),
\]
where $Q(\alpha,\alpha')$ is the matrix $Q$ of the point $(\alpha,\alpha')\in F^2$.
If $v\in F^e$ has unit denominators, the coordinate of $\rho_v(B)$ at the pair edge $J_m$ is $\rho_{v_{2m-1},v_{2m}}$ of the block of $B$ on $J_m\times J_m$, by \eqref{eq:PA:rho}.
A block of $\Theta$ on one pair contributes to the forms through the linear forms $\phi_{\alpha,\alpha'}$, and we need two of them to be independent.

\begin{lemma}\label{app:PA:lem8}
Write the entries of a $2\times2$ matrix $\vartheta$ as $\vartheta_{11},\vartheta_{12},\vartheta_{21},\vartheta_{22}$.
\begin{enumerate}[label=(\roman*)]
\item $\phi_{1,1}(\vartheta)=\vartheta_{11}+\vartheta_{22}-2\vartheta_{12}-2\vartheta_{21}$.
\item If $\gamma\in F$ and $2\gamma\ne1$, then
\begin{equation}\label{eq:PA:twoforms}
\phi_{1,\gamma}(\vartheta)=\gamma\,\vartheta_{11}+\frac{\gamma}{2\gamma-1}\,\vartheta_{22}-\gamma(\gamma+1)\,\vartheta_{12}-\frac{2\gamma}{2\gamma-1}\,\vartheta_{21}.
\end{equation}
\item If moreover $\gamma\ne0$ and $\gamma\ne1$, then $\phi_{1,1}$ and $\phi_{1,\gamma}$ are linearly independent, in every characteristic.
\item The set of $(\alpha,\alpha')\in F^2$ with $2\alpha\ne1$ and $2\alpha'\ne1$ at which $\phi_{1,1}$ and $\phi_{\alpha,\alpha'}$ are linearly independent is a nonempty open subset of $F^2$.
\end{enumerate}
\end{lemma}

\begin{proof}
We have $Q(1,\gamma)=\left(\begin{smallmatrix}0&\gamma\\ \gamma&\gamma^2-\gamma\end{smallmatrix}\right)$.
The matrix $B=\vartheta Q(1,\gamma)+Q(1,\gamma)\vartheta^{\mathsf T}$ has the entries
\[
B_{11}=2\gamma\,\vartheta_{12},\qquad B_{22}=2\gamma\,\vartheta_{21}+2(\gamma^2-\gamma)\,\vartheta_{22},\qquad B_{12}=\gamma\,\vartheta_{11}+(\gamma^2-\gamma)\,\vartheta_{12}+\gamma\,\vartheta_{22}.
\]
Then $\phi_{1,\gamma}(\vartheta)=B_{12}-\gamma B_{11}-(2\gamma-1)^{-1}B_{22}$.
Collecting terms gives \eqref{eq:PA:twoforms}: the coefficient of $\vartheta_{12}$ is $\gamma^2-\gamma-2\gamma^2=-\gamma(\gamma+1)$, and that of $\vartheta_{22}$ is $\gamma-2(\gamma^2-\gamma)/(2\gamma-1)=\gamma/(2\gamma-1)$.
Part (i) is the case $\gamma=1$.

For (iii) suppose first that the characteristic is not two.
The minor of the coefficients of $\vartheta_{11}$ and $\vartheta_{22}$ in $\phi_{1,1}$ and $\phi_{1,\gamma}$ is
\[
\det\begin{pmatrix}1&1\\ \gamma&\dfrac{\gamma}{2\gamma-1}\end{pmatrix}=\frac{\gamma}{2\gamma-1}-\gamma=\frac{2\gamma(1-\gamma)}{2\gamma-1},
\]
which is nonzero.
In characteristic two, $\phi_{1,1}(\vartheta)=\vartheta_{11}+\vartheta_{22}$ and $\phi_{1,\gamma}(\vartheta)=\gamma\vartheta_{11}+\gamma\vartheta_{22}+\gamma(\gamma+1)\vartheta_{12}$, and the minor of the coefficients of $\vartheta_{11}$ and $\vartheta_{12}$ is $\gamma(\gamma+1)$, which is nonzero because $\gamma\ne0,1$.

For (iv), the coefficients of $\phi_{\alpha,\alpha'}$ are regular functions on the open set where $2\alpha\ne1$ and $2\alpha'\ne1$.
Independence of the two forms is the nonvanishing of one of the $2\times2$ minors of their $2\times4$ matrix of coefficients, an open condition.
The set is nonempty by (iii), because the infinite field $F$ contains an element $\gamma$ with $\gamma\ne0$, $\gamma\ne1$ and $2\gamma\ne1$.
\end{proof}

The next lemma describes the quotients at the forms of this subsection and the images of the two kinds of entries of $\Theta$.

\begin{lemma}\label{app:PA:lem9}
Let $w$ be a list of this subsection and let $s$ be a form whose point $v$ has unit denominators.
\begin{enumerate}[label=(\roman*)]
\item The space $\rho_s(S)$ contains $\epsilon_{uy}$ for every cross edge $\{u,y\}$.
Let $\bar\rho_s\colon\mathcal S\to F^r$ be $\rho_s$ followed by the projection $\zeta\mapsto(\zeta_{J_1},\dots,\zeta_{J_r})$ onto the coordinates at the pair edges, and let $N_s\subseteq F^r$ be spanned by $\bar\rho_s(Q_j)$ for $3\le j\le r$.
Then the projection induces an isomorphism from $F^E/\rho_s(S)$ onto $F^r/N_s$, under which $[\zeta]_s$ corresponds to the class of $(\zeta_{J_1},\dots,\zeta_{J_r})$.
\item If $s$ is the cross form of $\{u,y\}$, then for every $\Theta\in\mathrm M_e(F)$ the image of $\Theta$ at $s$ is
\[
\bigl[\Theta_{u^*y}\,\epsilon_{J_{m(u)}}+\Theta_{y^*u}\,\epsilon_{J_{m(y)}}\bigr]_s .
\]
In particular every element of $\mathcal T_{\rm in}$ is invisible at every cross form.
\item Let $1\le m\le r$, and let $\Theta\in\mathcal T_{\rm in}$ vanish outside $J_m\times J_m$, with block $\vartheta$ on $J_m\times J_m$.
Then the image of $\Theta$ at $s$ is $\phi_{v_{2m-1},v_{2m}}(\vartheta)\,[\epsilon_{J_m}]_s$.
It is zero if $v_{2m-1}=v_{2m}=0$.
\end{enumerate}
\end{lemma}

\begin{proof}
For (i), the matrices $\Delta_{uy}$ with $\{u,y\}\in E_\times$ lie in $S$, and $\rho_s(\Delta_{uy})=\epsilon_{uy}$ by \cref{app:PA:lem5}(ii).
The space $F^E$ is the direct sum of the span of the vectors $\epsilon_{uy}$ at cross edges and the span of the vectors $\epsilon_{J_m}$, and $\rho_s(S)$ is spanned by the first summand and the vectors $\rho_s(Q_j)$, $3\le j\le r$.
This gives (i).

For (ii), the point of $s$ is $\mathbf 1_{uy}$, and we apply \cref{app:PA:lem6}.
Since $m(u)\ne m(y)$, the partner $u^*$ is not in $\{u,y\}$, and the coordinate at the pair edge $\{u^*,u\}$ is $\Theta_{u^*y}$.
Likewise the coordinate at $\{y^*,y\}$ is $\Theta_{y^*u}$.
A pair edge disjoint from $\{u,y\}$ has coordinate zero.
All other terms of \cref{app:PA:lem6} are at cross edges, and they vanish in the quotient by (i).
The entries $\Theta_{u^*y}$ and $\Theta_{y^*u}$ are cross entries, so they vanish for $\Theta\in\mathcal T_{\rm in}$.

For (iii), put $B=\Theta Q_s+Q_s\Theta^{\mathsf T}$.
Put $\bar v=(v_{2m-1},v_{2m})$.
By \cref{app:PA:lem7}(i) with $K=J_m$, every entry of $B$ with both indices outside $J_m$ vanishes, and the block of $B$ on $J_m\times J_m$ is $\vartheta Q(\bar v)+Q(\bar v)\vartheta^{\mathsf T}$.
The coordinate of $\rho_s(B)$ at a pair edge $J_{m'}$ with $m'\ne m$ involves only entries of $B$ in $J_{m'}\times J_{m'}$, and these vanish.
The coordinate at $J_m$ is $\phi_{v_{2m-1},v_{2m}}(\vartheta)$.
The remaining coordinates are at cross edges and vanish in the quotient.
If $v$ vanishes on $J_m$, then $Q(0,0)=0$ and the image is zero.
\end{proof}

We now fill the cross forms.
The free points used here join the two anchor pairs to their own pair, and one coordinate on the second anchor pair is a parameter $\omega_j$.
Different values of $\omega_j$ make the quotients at the cross forms between two free pairs different from each other.

\begin{lemma}\label{app:PA:lem10}
Let $\omega_3,\dots,\omega_r$ be distinct nonzero elements of $F$.
For $3\le j\le r$ let $w^{(j)}$ be the point with coordinate $\omega_j$ at $4$, coordinate $1$ at $1$, $2$, $3$, $2j-1$ and $2j$, and coordinate $0$ elsewhere.
At this list $\mathcal T_\times$ fills the cross forms.
\end{lemma}

\begin{proof}
When $r=2$ there are no free points, and the argument below applies with no vectors $\bar\rho_s(Q_j)$.
Fix the cross form $s$ of an edge $\{u,y\}$, and put $m=m(u)$ and $m'=m(y)$.
Its point $\mathbf 1_{uy}$ has unit denominators.

We compute $\bar\rho_s(Q_j)$ for $3\le j\le r$.
The matrix $Q_j$ has the entries $1$ at the pair edges $J_1$ and $J_j$, the entry $\omega_j$ at $J_2=\{3,4\}$, and zero at the other pair edges.
Its only nonzero diagonal entry is $\omega_j^2-\omega_j$, at the coordinate $4$.
By \eqref{eq:PA:rho} with $v=\mathbf 1_{uy}$, the coordinate of $\rho_s(Q_j)$ at a pair edge disjoint from $\{u,y\}$ is the entry of $Q_j$ there.
At the pair edge $\{u,u^*\}$ it is $(Q_j)_{uu^*}+(Q_j)_{u^*u^*}$, and similarly for $y$.
So
\[
\bar\rho_s(Q_j)=\epsilon_{J_1}+(\omega_j+g_j)\,\epsilon_{J_2}+\epsilon_{J_j},
\]
where $g_j=\omega_j^2-\omega_j$ if $3\in\{u,y\}$, which is the case in which the coordinate $4$ is the partner of an endpoint of the edge, and $g_j=0$ otherwise.
These $r-2$ vectors are linearly independent, and together with $\epsilon_{J_1}$ and $\epsilon_{J_2}$ they form a basis of $F^r$.
By \cref{app:PA:lem9}(i) the quotient $F^E/\rho_s(S)$ has dimension two, with basis $[\epsilon_{J_1}]_s$, $[\epsilon_{J_2}]_s$, and
\[
[\epsilon_{J_j}]_s=-[\epsilon_{J_1}]_s-(\omega_j+g_j)\,[\epsilon_{J_2}]_s\qquad(3\le j\le r).
\]

By \cref{app:PA:lem9}(ii) the image of $\Theta$ at $s$ is $\Theta_{u^*y}[\epsilon_{J_m}]_s+\Theta_{y^*u}[\epsilon_{J_{m'}}]_s$.
We claim that $[\epsilon_{J_m}]_s$ and $[\epsilon_{J_{m'}}]_s$ are linearly independent.
We write classes by their coordinates in the basis $[\epsilon_{J_1}]_s$, $[\epsilon_{J_2}]_s$, and we may assume $m<m'$.
There are four cases.
\begin{enumerate}[label=(\alph*)]
\item If $m,m'\ge3$, the edge does not meet $J_2$, so $g_m=g_{m'}=0$, and the two classes are $(-1,-\omega_m)$ and $(-1,-\omega_{m'})$, with determinant $\omega_{m'}-\omega_m\ne0$.
\item If $m=1$ and $m'\ge3$, again $g_{m'}=0$, and the classes $(1,0)$ and $(-1,-\omega_{m'})$ have determinant $-\omega_{m'}\ne0$.
\item If $m=2$ and $m'\ge3$, the classes $(0,1)$ and $(-1,-\omega_{m'}-g_{m'})$ have determinant $1$, whatever the value of $g_{m'}$.
\item If $m=1$ and $m'=2$, the classes are $(1,0)$ and $(0,1)$.
\end{enumerate}
So the two entries $\Theta_{u^*y}$ and $\Theta_{y^*u}$ alone produce every element of the quotient at $s$.

A cross entry $\Theta_{xz}$ occurs in the image at the cross form of $\{u,y\}$ only if $u^*=x$ and $y=z$, or $y^*=x$ and $u=z$; in both cases $\{u,y\}=\{x^*,z\}$.
So every cross entry occurs at exactly one cross form, namely that of $\{x^*,z\}$, and the two entries at one cross form are different.
Hence the map from $\mathcal T_\times$ to the product of the quotients at the cross forms is onto, and $\mathcal T_\times$ fills the cross forms.
\end{proof}

The free forms are filled by the inner entries.
For $r\ge4$ the free points form a cycle: the point of the free form $j$ has the value $(1,1)$ on its own pair and free values on the next pair of the cycle.
A block of $\Theta$ on one pair then acts at two free forms, through the two linear forms of \cref{app:PA:lem8}.

\begin{lemma}\label{app:PA:lem11}
There is a list of this subsection at which $\mathcal T_{\rm in}$ fills the free forms.
\end{lemma}

\begin{proof}
When $r=2$ there are no free forms.

When $r=3$, let $w^{(3)}=\mathbf 1_{\{1,\dots,6\}}$.
This point has unit denominators, and $Q_3$ has zero diagonal and all off-diagonal entries $1$, so $\bar\rho_3(Q_3)=\epsilon_{J_1}+\epsilon_{J_2}+\epsilon_{J_3}$ by \cref{app:PA:lem5}(ii).
The quotient at the free form has dimension two, with basis $[\epsilon_{J_1}]_3$, $[\epsilon_{J_2}]_3$.
Let $\Theta$ be diagonal with entries $\theta_1,\dots,\theta_6$; it lies in $\mathcal T_{\rm in}$.
By \cref{app:PA:lem7}(ii) the matrix $\Theta Q_3+Q_3\Theta^{\mathsf T}$ has zero diagonal and the entry $\theta_x+\theta_z$ at $(x,z)$ for $x\ne z$.
So the image of $\Theta$ is $\sum_{m=1}^3(\theta_{2m-1}+\theta_{2m})[\epsilon_{J_m}]_3$.
With $\theta_1$ and $\theta_3$ arbitrary and the other entries zero it is $\theta_1[\epsilon_{J_1}]_3+\theta_3[\epsilon_{J_2}]_3$, which is any element of the quotient.

Now let $r\ge4$ and $t=r-2\ge2$.
Arrange the indices $3,\dots,r$ in a cycle, and write $j^+$ for the successor and $j^-$ for the predecessor of $j$.
Colour the indices with colours $1,2,3$ so that $j$ and $j^+$ have different colours for every $j$: if $t$ is even we alternate the colours $1$ and $2$ along the cycle, and if $t$ is odd we do the same and give the last index of the cycle the colour $3$.
We attach the anchor pair $J_1$ to the colour $1$, the anchor pair $J_2$ to the colour $2$, and both anchor pairs to the colour $3$.
For parameters $(\alpha_j,\alpha'_j)\in F^2$, $3\le j\le r$, let $w^{(j)}$ be the point with coordinate $1$ on $J_j$ and on the anchor pairs attached to the colour of $j$, with coordinates $\alpha_j$ and $\alpha'_j$ at $2j^+-1$ and $2j^+$, and with coordinate $0$ elsewhere.
These lists form an affine space $F^{2t}$ of parameters.
Consider the following conditions on the parameters.
\begin{enumerate}[label=(C\arabic*)]
\item $2\alpha_j\ne1$ and $2\alpha'_j\ne1$ for all $j$.
\item For every $j$, the $r$ vectors $\bar\rho_j(Q_{j'})$, $3\le j'\le r$, together with $\epsilon_{J_j}$ and $\epsilon_{J_{j^+}}$, form a basis of $F^r$.
\item For every $i\in\{3,\dots,r\}$, the linear forms $\phi_{1,1}$ and $\phi_{\alpha_{i^-},\alpha'_{i^-}}$ are linearly independent.
\end{enumerate}
Condition (C1) says that all free points have unit denominators, so that $\bar\rho_j$ is defined.
Each condition defines an open subset of $F^{2t}$.
For (C2) this is the nonvanishing of a determinant whose entries are regular functions on the open set (C1), and for (C3) it is \cref{app:PA:lem8}(iv).

All three open sets are nonempty.
At the parameter $0$ all free points have coordinates $0$ and $1$, so (C1) holds.
There, by \cref{app:PA:lem5}(ii), $\bar\rho_j(Q_{j'})=\epsilon_{J_{j'}}+\eta_{j'}$, where $\eta_{j'}$ is $\epsilon_{J_1}$, $\epsilon_{J_2}$ or $\epsilon_{J_1}+\epsilon_{J_2}$ according to the colour of $j'$.
The span of these vectors and of $\epsilon_{J_j}$, $\epsilon_{J_{j^+}}$ contains $\eta_j$ and $\eta_{j^+}$.
Any two different vectors among $\epsilon_{J_1}$, $\epsilon_{J_2}$, $\epsilon_{J_1}+\epsilon_{J_2}$ span the plane of the anchor coordinates, with determinant $\pm1$ in every characteristic.
So the span contains $\epsilon_{J_1}$ and $\epsilon_{J_2}$, hence every $\epsilon_{J_{j'}}$, and the $r$ vectors form a basis; this is (C2) at the parameter $0$.
Condition (C3) for the index $i$ depends only on $(\alpha_{i^-},\alpha'_{i^-})$, and by \cref{app:PA:lem8}(iv) it holds on a nonempty open set of these two parameters.
By \cref{app:PA:lem4} the three open sets have a common point, and we fix the parameters there.

Let $\mathcal T_\circ\subseteq\mathcal T_{\rm in}$ be the space of matrices that vanish outside $\bigcup_{i=3}^{r}J_i\times J_i$, and write $\vartheta^{(i)}$ for the block of $\Theta\in\mathcal T_\circ$ on $J_i\times J_i$.
The point $w^{(j)}$ takes the values $(1,1)$ on $J_i$ if $i=j$, the values $(\alpha_j,\alpha'_j)$ on $J_i$ if $i=j^+$, and the values $(0,0)$ on $J_i$ for the other $i\ge3$.
Since $t\ge2$ we have $j\ne j^+$.
By \cref{app:PA:lem9}(iii) the image of $\Theta\in\mathcal T_\circ$ at the free form $j$ is therefore
\[
\phi_{1,1}\bigl(\vartheta^{(j)}\bigr)\,[\epsilon_{J_j}]_j+\phi_{\alpha_j,\alpha'_j}\bigl(\vartheta^{(j^+)}\bigr)\,[\epsilon_{J_{j^+}}]_j .
\]
By (C2) the classes $[\epsilon_{J_j}]_j$ and $[\epsilon_{J_{j^+}}]_j$ form a basis of the quotient at $j$, which has dimension two.
A target at $j$ is therefore given by two scalars $x_j,y_j$, and it is reached if and only if $\phi_{1,1}(\vartheta^{(j)})=x_j$ and $\phi_{\alpha_j,\alpha'_j}(\vartheta^{(j^+)})=y_j$.
Collecting these conditions by blocks, the block $\vartheta^{(i)}$ must satisfy
\[
\phi_{1,1}\bigl(\vartheta^{(i)}\bigr)=x_i,\qquad \phi_{\alpha_{i^-},\alpha'_{i^-}}\bigl(\vartheta^{(i)}\bigr)=y_{i^-},
\]
and no other condition.
By (C3) each of these systems has a solution, and the blocks are independent of each other.
So $\mathcal T_\circ$, and therefore $\mathcal T_{\rm in}$, fills the free forms.
\end{proof}

\begin{proposition}\label{app:PA:prop3}
Let $e\ge4$ be even and $h=\binom e2-2$.
There are points $w^{(3)},\dots,w^{(r)}$ such that, for the list consisting of these points and of the points $\mathbf 1_{uy}$ of all cross edges, the differential of $\Phi$ at $(w,I,I)$ is onto.
For $e=4$ the list consists of the four points of the cross edges, and for $e=6$ one can take $w^{(3)}=\mathbf 1_{\{1,\dots,6\}}$.
\end{proposition}

\begin{proof}
Let $U_1\subseteq X$ be the set of lists at which $\mathcal T_\times$ fills the cross forms, and $U_2\subseteq X$ the set of lists at which $\mathcal T_{\rm in}$ fills the free forms.
Both are open by \cref{app:PA:lem4}, and nonempty by \cref{app:PA:lem10,app:PA:lem11}.
By \cref{app:PA:lem4} they have a common point, and we take the free points there.
The points of the cross forms have unit denominators at every list, so by \cref{app:PA:lem9}(ii) every element of $\mathcal T_{\rm in}$ is invisible at every cross form.
\Cref{app:PA:lem3}, applied with $R_1$ the cross forms, $\mathcal T_1=\mathcal T_\times$, $R_2$ the free forms and $\mathcal T_2=\mathcal T_{\rm in}$, shows that $\mathcal T_\times+\mathcal T_{\rm in}=\mathrm M_e(F)$ fills all forms.
For $e=4$ the space $X$ is a point.
For $e=6$ the list of \cref{app:PA:lem10} with $\omega_3=1$ is the list of \cref{app:PA:lem11}, so both statements hold at the point $w^{(3)}=\mathbf 1_{\{1,\dots,6\}}$.
\end{proof}

\subsection{Two more relations: odd embedding dimension}\label{sec:app:PA:odd}

For odd $e$ the coordinates cannot all be paired, and a coordinate left over after pairing does not fit the argument of \cref{sec:app:PA:even}.
Consider the form of a cross edge $\{u,y\}$ in which $y$ is the left-over coordinate.
By \cref{app:PA:lem6} the common variation reaches only one coordinate at the pair edges there, the coordinate at the pair of $u$, while the quotient at this form has dimension two.
We therefore put the left-over coordinate together with one pair into a block of three coordinates, which has three inner edges.
The argument then has the structure of \cref{sec:app:PA:even}, with one more kind of cross form, the forms of edges that join a pair to the block of three.
A determinant of size three settles this kind.

Let $e=2s+3$ with $s\ge2$, so that $e\ge7$.
The blocks are $J_0=\{1,2,3\}$ and the pairs $J_m=\{2m+2,2m+3\}$ for $1\le m\le s$.
For a coordinate $x$ in a pair we write $x^*$ for the other element of the pair.
An edge contained in a block is an inner edge.
There are $s+3$ inner edges: the $s$ pair edges $J_m$ and the three edges $\{1,2\}$, $\{1,3\}$, $\{2,3\}$ of $J_0$.
We write $E_{\rm in}$ for the set of inner edges and $E_\times$ for the set of cross edges, which join two different blocks.
The lists of this subsection consist of the points $\mathbf 1_{uy}$ for $\{u,y\}\in E_\times$, which are fixed, and of $s+1$ free points: the point $w^{(0)}$ of the special form and the points $w^{(m)}$ of the pair forms, $1\le m\le s$.
The free points vary in $X=(F^e)^{s+1}$.
The number of forms is $\binom e2-(s+3)+(s+1)=\binom e2-2$.
For two different blocks $J_n$ and $J_{n'}$ let $R_{nn'}$ be the set of cross forms of the edges that join them, and let $\mathcal T_{nn'}$ be the space of matrices that vanish outside $(J_n\times J_{n'})\cup(J_{n'}\times J_n)$.
Let $\mathcal T_{\rm in}$ be the space of matrices that vanish outside $\bigcup_nJ_n\times J_n$.
Then $\mathrm M_e(F)$ is the direct sum of $\mathcal T_{\rm in}$ and of the spaces $\mathcal T_{nn'}$.
For $1\le m\le s$ the coordinate of $\rho_v$ at the pair edge $J_m$ is $\rho_{v_{2m+2},v_{2m+3}}$ of the block on $J_m\times J_m$, and the linear forms $\phi_{\alpha,\alpha'}$ of \cref{sec:app:PA:even} enter as before.

\begin{lemma}\label{app:PA:lem12}
Let $w$ be a list of this subsection and let $s'$ be a form whose point $v$ has unit denominators.
\begin{enumerate}[label=(\roman*)]
\item The space $\rho_{s'}(S)$ contains $\epsilon_{uy}$ for every cross edge $\{u,y\}$.
Let $\bar\rho_{s'}\colon\mathcal S\to F^{E_{\rm in}}$ be $\rho_{s'}$ followed by the projection onto the coordinates at the inner edges, and let $N_{s'}$ be the span of the vectors $\bar\rho_{s'}(Q_{s''})$ for the $s+1$ free forms $s''$.
Then the projection induces an isomorphism from $F^E/\rho_{s'}(S)$ onto $F^{E_{\rm in}}/N_{s'}$.
\item If $s'$ is the cross form of $\{u,y\}$ with $u\in J_n$ and $y\in J_{n'}$, then for every $\Theta\in\mathrm M_e(F)$ the image of $\Theta$ at $s'$ is
\[
\Bigl[\sum_{x\in J_n\setminus\{u\}}\Theta_{xy}\,\epsilon_{xu}+\sum_{x\in J_{n'}\setminus\{y\}}\Theta_{xu}\,\epsilon_{xy}\Bigr]_{s'} .
\]
All entries of $\Theta$ in this expression lie in $(J_n\times J_{n'})\cup(J_{n'}\times J_n)$.
Hence every element of $\mathcal T_{\rm in}$, and every element of $\mathcal T_{n_1n_1'}$ with $\{n_1,n_1'\}\ne\{n,n'\}$, is invisible at $s'$.
\item Let $1\le m\le s$, and let $\Theta$ vanish outside $J_m\times J_m$, with block $\vartheta$ there.
Then the image of $\Theta$ at $s'$ is $\phi_{v_{2m+2},v_{2m+3}}(\vartheta)\,[\epsilon_{J_m}]_{s'}$, and it is zero if $v$ vanishes on $J_m$.
\end{enumerate}
\end{lemma}

\begin{proof}
Part (i) is proved as \cref{app:PA:lem9}(i): the matrices $\Delta_{uy}$ of the cross edges lie in $S$ and $\rho_{s'}(\Delta_{uy})=\epsilon_{uy}$.
For (ii) the point of $s'$ is $\mathbf 1_{uy}$, and \cref{app:PA:lem6} gives all coordinates of $\rho_{s'}(\Theta\Delta_{uy}+\Delta_{uy}\Theta^{\mathsf T})$.
The inner edges among the edges $\{x,u\}$ with $x\notin\{u,y\}$ are those with $x\in J_n\setminus\{u\}$, and their coefficient is $\Theta_{xy}$.
In the same way the inner edges among the edges $\{x,y\}$ are those with $x\in J_{n'}\setminus\{y\}$, with coefficient $\Theta_{xu}$.
The edge $\{u,y\}$ is a cross edge, and edges disjoint from $\{u,y\}$ have coordinate zero.
The coordinates at cross edges vanish in the quotient by (i).
The entries $\Theta_{xy}$ with $x\in J_n$ and $\Theta_{xu}$ with $x\in J_{n'}$ lie in $J_n\times J_{n'}$ and in $J_{n'}\times J_n$.
Part (iii) is proved as \cref{app:PA:lem9}(iii), using \cref{app:PA:lem7}(i) with $K=J_m$.
\end{proof}

By \cref{app:PA:lem12}(ii) the cross forms of different pairs of blocks do not interact.
We fill the forms in $R_{nn'}$ with $\mathcal T_{nn'}$ for each pair of blocks separately, each time at a list chosen for that pair of blocks.

\begin{lemma}\label{app:PA:lem13}
Let $1\le i<j\le s$.
Give the pair form $m$ the point $\mathbf 1_{J_m}$ for $m\ne i,j$, the pair form $i$ the point $\mathbf 1_{J_i\cup\{1,2\}}$, the pair form $j$ the point $\mathbf 1_{J_j\cup\{1,3\}}$, and the special form the point $\mathbf 1_{\{2,3\}}$.
At this list $\mathcal T_{ij}$ fills the forms in $R_{ij}$.
\end{lemma}

\begin{proof}
Let $s'$ be the cross form of $\{u,y\}$ with $u\in J_i$ and $y\in J_j$; its point has unit denominators.
All free points have coordinates $0$ and $1$, so by \cref{app:PA:lem5}(ii) the vectors $\bar\rho_{s'}(Q_{s''})$ of the free forms are $\epsilon_{J_m}$ for $m\ne i,j$, then $\epsilon_{J_i}+\epsilon_{12}$, $\epsilon_{J_j}+\epsilon_{13}$, and $\epsilon_{23}$.
Together with $\epsilon_{12}$ and $\epsilon_{13}$ they form a basis of $F^{E_{\rm in}}$.
So the quotient at $s'$ has dimension two, with basis $[\epsilon_{12}]_{s'}$, $[\epsilon_{13}]_{s'}$, and $[\epsilon_{J_i}]_{s'}=-[\epsilon_{12}]_{s'}$, $[\epsilon_{J_j}]_{s'}=-[\epsilon_{13}]_{s'}$.
By \cref{app:PA:lem12}(ii) the image of $\Theta$ at $s'$ is
\[
\Theta_{u^*y}[\epsilon_{J_i}]_{s'}+\Theta_{y^*u}[\epsilon_{J_j}]_{s'}=-\Theta_{u^*y}[\epsilon_{12}]_{s'}-\Theta_{y^*u}[\epsilon_{13}]_{s'} .
\]
So the two entries $\Theta_{u^*y}$ and $\Theta_{y^*u}$ produce every element of the quotient at $s'$.
As $\{u,y\}$ runs over the four edges between $J_i$ and $J_j$, these entries run over the eight positions of $(J_i\times J_j)\cup(J_j\times J_i)$, each exactly once: the entry $\Theta_{xz}$ occurs only at the form of $\{x^*,z\}$, as in the proof of \cref{app:PA:lem10}.
Hence $\mathcal T_{ij}$ fills the forms in $R_{ij}$.
\end{proof}

The cross forms between a pair $J_j$ and the block of three are the new kind.
At such a form the image of $\Theta$ involves three entries shared by three forms and one entry particular to each form.
The free points are chosen so that the difference of two of them gives a fixed relation $q$ among the three inner edges of $J_0$, and the point of the pair form $j$ is general on $J_0$.

\begin{lemma}\label{app:PA:lem14}
Let $1\le j\le s$, choose $l\in\{1,\dots,s\}$ with $l\ne j$, and choose $z_1,z_2,z_3\in F$ with
\begin{equation}\label{eq:PA:det14}
z_1z_2z_3\,(z_1+z_2)\,(z_1+z_2-1)\,(z_1+z_2+z_3-1)\ne0 .
\end{equation}
Give the pair form $m$ the point $\mathbf 1_{J_m}$ for $m\ne j,l$, the pair form $l$ the point $\mathbf 1_{J_l\cup\{1,3\}}$, the pair form $j$ the point $\mathbf 1_{J_j}+z_1\mathbf 1_1+z_2\mathbf 1_2+z_3\mathbf 1_3$, and the special form the point $\mathbf 1_{J_l\cup\{2,3\}}$.
At this list $\mathcal T_{0j}$ fills the forms in $R_{0j}$.
\end{lemma}

\begin{proof}
We order the three inner edges of $J_0$ as $\{1,2\}$, $\{1,3\}$, $\{2,3\}$ and identify the span of $\epsilon_{12},\epsilon_{13},\epsilon_{23}$ with $F^3$.
Put $q=\epsilon_{23}-\epsilon_{13}=(0,-1,1)$.
Fix $v\in J_j$ and $i\in J_0$, and let $s'$ be the cross form of $\{v,i\}$; its point $\mathbf 1_{vi}$ has unit denominators.

We compute the vectors $\bar\rho_{s'}(Q_{s''})$ of the free forms.
For the pair forms $m\ne j$ and for the special form the points have coordinates $0$ and $1$, and by \cref{app:PA:lem5}(ii) the vectors are $\epsilon_{J_m}$ for $m\ne j,l$, then $\epsilon_{J_l}+\epsilon_{13}$ for the pair form $l$, and $\epsilon_{J_l}+\epsilon_{23}$ for the special form.
The matrix $Q_j$ of the pair form $j$ has on $J_j\times J_j$ the block $Q(1,1)$, which has zero diagonal and off-diagonal entries $1$, and on $J_0\times J_0$ the block $Q(z_1,z_2,z_3)$, with diagonal entries $z_x^2-z_x$; its blocks on the other pairs vanish.
In \eqref{eq:PA:rho} with the point $\mathbf 1_{vi}$, the coordinate at the pair edge $J_j=\{v,v^*\}$ is $(Q_j)_{vv^*}+(Q_j)_{v^*v^*}=1$.
At an edge $\{i,x\}$ of $J_0$ the coordinate is $(Q_j)_{ix}+(Q_j)_{xx}$, and at the edge of $J_0$ that does not contain $i$ it is the entry of $Q_j$ there.
So $\bar\rho_{s'}(Q_j)=\epsilon_{J_j}+p_i$, where, in the order of the edges fixed above,
\begin{equation}\label{eq:PA:pvectors}
\begin{aligned}
p_1&=\bigl(z_1z_2+z_2^2-z_2,\ z_1z_3+z_3^2-z_3,\ z_2z_3\bigr),\\
p_2&=\bigl(z_1z_2+z_1^2-z_1,\ z_1z_3,\ z_2z_3+z_3^2-z_3\bigr),\\
p_3&=\bigl(z_1z_2,\ z_1z_3+z_1^2-z_1,\ z_2z_3+z_2^2-z_2\bigr).
\end{aligned}
\end{equation}
The span $N_{s'}$ of the $s+1$ vectors of the free forms contains $q$, the difference of the vectors of the special form and of the pair form $l$.
Replacing the vector of the special form by $q$ does not change the span.
The new $s+1$ vectors are linearly independent: $s$ of them have the $s$ standard basis vectors as their coordinates at the pair edges, and the last one, $q$, is nonzero and has no coordinates at the pair edges.
Let $\pi$ be the linear map from $F^{E_{\rm in}}$ to $F^3/Fq$ that sends $\epsilon_{J_m}$ to $0$ for $m\ne j,l$, sends $\epsilon_{J_l}$ to the class of $-\epsilon_{13}$, sends $\epsilon_{J_j}$ to the class of $-p_i$, and sends each of $\epsilon_{12},\epsilon_{13},\epsilon_{23}$ to its class.
It is onto, and it vanishes on the generators of $N_{s'}$.
Its kernel has dimension $(s+3)-2=s+1=\dim N_{s'}$, so its kernel is $N_{s'}$, and $\pi$ identifies the quotient at $s'$ with $F^3/Fq$.

By \cref{app:PA:lem12}(ii), with $u=v$ and $y=i$, the image of $\Theta$ at $s'$ corresponds under $\pi$ to the class of
\begin{equation}\label{eq:PA:pairtriple}
\sum_{x\in J_0\setminus\{i\}}\Theta_{xv}\,\epsilon_{\{i,x\}}-\Theta_{v^*i}\,p_i .
\end{equation}
The entries $\Theta_{1v},\Theta_{2v},\Theta_{3v}$ occur at the three forms of the edges $\{v,1\}$, $\{v,2\}$, $\{v,3\}$, and the entry $\Theta_{v^*i}$ occurs only at the form of $\{v,i\}$.
For each $i\in J_0$ let $\psi_i\colon F^3\to F$ be the linear form $\psi_i(\zeta)=\det(q;p_i;\zeta)$, the determinant of the $3\times3$ matrix with rows $q$, $p_i$, $\zeta$.
It vanishes on $q$ and on $p_i$, so it is defined on $F^3/Fq$ and kills the class of $p_i$.
Expanding the determinant along its last row,
\[
\psi_i(\zeta)=-(p_{i,13}+p_{i,23})\,\zeta_{12}+p_{i,12}\,\zeta_{13}+p_{i,12}\,\zeta_{23},
\]
where $p_{i,12},p_{i,13},p_{i,23}$ are the coordinates of $p_i$.
Let targets $\zeta^{(i)}\in F^3$ be given at the three forms of the edges $\{v,i\}$, $i\in J_0$.
We must choose the entries so that \eqref{eq:PA:pairtriple} and $\zeta^{(i)}$ have the same class in $F^3/Fq$ for $i=1,2,3$.
Applying $\psi_i$ to the equation for $i$ removes $\Theta_{v^*i}$, and the three resulting equations read $H\,(\Theta_{1v},\Theta_{2v},\Theta_{3v})^{\mathsf T}=\bigl(\psi_1(\zeta^{(1)}),\psi_2(\zeta^{(2)}),\psi_3(\zeta^{(3)})\bigr)^{\mathsf T}$, where $H_{ix}=\psi_i(\epsilon_{\{i,x\}})$ for $x\ne i$ and $H_{ii}=0$.
By \eqref{eq:PA:pvectors},
\[
H=\begin{pmatrix}
0&-z_3(z_1+z_2+z_3-1)&z_2(z_1+z_2-1)\\
-z_3(z_1+z_2+z_3-1)&0&z_1(z_1+z_2-1)\\
z_1z_2&z_1z_2&0
\end{pmatrix}.
\]
Expanding along the first row,
\begin{equation}\label{eq:PA:detH}
\det H=-z_1z_2z_3\,(z_1+z_2)\,(z_1+z_2-1)\,(z_1+z_2+z_3-1),
\end{equation}
which is nonzero by \eqref{eq:PA:det14}.
This is an identity of polynomials with integer coefficients, valid in every characteristic, including two.
So the system has a unique solution $(\Theta_{1v},\Theta_{2v},\Theta_{3v})$.
Each row of $H$ is nonzero, so each $\psi_i$ is a nonzero linear form, and therefore $q$ and $p_i$ are linearly independent; the class of $p_i$ in $F^3/Fq$ is nonzero.
With $\Theta_{1v},\Theta_{2v},\Theta_{3v}$ chosen, the class of $\zeta^{(i)}-\sum_{x\ne i}\Theta_{xv}\epsilon_{\{i,x\}}$ is killed by $\psi_i$.
The kernel of $\psi_i$ in $F^3/Fq$ is the line spanned by the class of $p_i$, because $\psi_i$ is nonzero and the quotient has dimension two.
So there is a unique $\Theta_{v^*i}$ that makes \eqref{eq:PA:pairtriple} equal to the class of $\zeta^{(i)}$.
The six entries $\Theta_{xv}$ and $\Theta_{v^*x}$, $x\in J_0$, thus fill the three forms of the edges $\{v,x\}$.
The same holds for $v^*$ with the six entries $\Theta_{xv^*}$ and $\Theta_{vx}$, which are different from the first six.
Together these are the twelve positions of $(J_0\times J_j)\cup(J_j\times J_0)$, and $\mathcal T_{0j}$ fills the six forms in $R_{0j}$.
No division by two occurs.
\end{proof}

The free forms are filled by inner entries, as for even $e$.
The special form is filled first, by the two entries $\Theta_{12}$ and $\Theta_{13}$ inside $J_0$, and then the pair forms by the blocks of $\Theta$ on the pairs, which are invisible at the special form.

\begin{lemma}\label{app:PA:lem15}
There is a list of this subsection at which $\mathcal T_{\rm in}$ fills the free forms.
\end{lemma}

\begin{proof}
Arrange the indices $1,\dots,s$ of the pairs in a cycle, with successor $m^+$ and predecessor $m^-$, and colour them with colours $1,2,3$ as in the proof of \cref{app:PA:lem11}, so that $m$ and $m^+$ have different colours; this is possible because $s\ge2$.
We attach the set $\{1,2\}$ to the colour $1$, the set $\{1,3\}$ to the colour $2$, and the set $\{1,2,3\}$ to the colour $3$.
The special form gets the fixed point $w^{(0)}=\mathbf 1_{\{2,3\}}$.
For parameters $(\alpha_m,\alpha'_m)\in F^2$ the pair form $m$ gets the point with coordinate $1$ on $J_m$ and on the subset of $J_0$ attached to its colour, with coordinates $\alpha_m$ and $\alpha'_m$ on the two elements of $J_{m^+}$, and with coordinate $0$ elsewhere.
Consider the following conditions on the parameters.
\begin{enumerate}[label=(C\arabic*)]
\item $2\alpha_m\ne1$ and $2\alpha'_m\ne1$ for all $m$.
\item For every pair form $m$, the $s+1$ vectors $\bar\rho_m(Q_{s''})$ of the free forms, together with $\epsilon_{J_m}$ and $\epsilon_{J_{m^+}}$, form a basis of $F^{E_{\rm in}}$.
For the special form, the $s+1$ vectors $\bar\rho_0(Q_{s''})$ together with $\epsilon_{12}$ and $\epsilon_{13}$ form a basis of $F^{E_{\rm in}}$.
\item For every $m$, the linear forms $\phi_{1,1}$ and $\phi_{\alpha_{m^-},\alpha'_{m^-}}$ are linearly independent.
\end{enumerate}
As in the proof of \cref{app:PA:lem11}, each condition defines an open subset of the space of parameters, and (C3) is nonempty by \cref{app:PA:lem8}(iv).
At the parameter $0$ all free points have coordinates $0$ and $1$, so (C1) holds.
There $\bar\rho(Q_{s''})$ is $\epsilon_{23}$ for the special form and $\epsilon_{J_{m'}}+\eta_{m'}$ for the pair form $m'$, at every form whose point has coordinates $0$ and $1$.
Here $\eta_{m'}$ is $\epsilon_{12}$, $\epsilon_{13}$ or $\epsilon_{12}+\epsilon_{13}+\epsilon_{23}$ according to the colour of $m'$.
At the pair form $m$ the span of these vectors and of $\epsilon_{J_m}$, $\epsilon_{J_{m^+}}$ contains $\epsilon_{23}$, $\eta_m$ and $\eta_{m^+}$.
Modulo $\epsilon_{23}$ the vectors $\eta$ are $\epsilon_{12}$, $\epsilon_{13}$ and $\epsilon_{12}+\epsilon_{13}$, and any two different ones span the classes of $\epsilon_{12}$ and $\epsilon_{13}$.
So the span contains the three inner edges of $J_0$ and then every $\epsilon_{J_{m'}}$, and the $s+3$ vectors form a basis.
At the special form the span of the $s+1$ vectors and of $\epsilon_{12}$, $\epsilon_{13}$ contains the three inner edges of $J_0$ and then every $\epsilon_{J_{m'}}$.
So (C2) holds at the parameter $0$.
By \cref{app:PA:lem4} the three open sets have a common point, and we fix the parameters there.

Let $\mathcal T_{\rm sp}$ be the space of matrices whose only nonzero entries are at $(1,2)$ and $(1,3)$, and $\mathcal T_{\rm pr}$ the space of matrices that vanish outside $\bigcup_{m=1}^sJ_m\times J_m$.
Both lie in $\mathcal T_{\rm in}$.
At the special form, whose point is $\mathbf 1_{\{2,3\}}$, \cref{app:PA:lem6} with $\{u,y\}=\{2,3\}$ and $x=1$ shows that the image of $\Theta\in\mathcal T_{\rm sp}$ is $\Theta_{13}[\epsilon_{12}]_0+\Theta_{12}[\epsilon_{13}]_0$; the coordinate at the edge $\{2,3\}$ is $\Theta_{22}+\Theta_{33}-2\Theta_{23}-2\Theta_{32}=0$.
By (C2) these two classes form a basis of the quotient at the special form, so $\mathcal T_{\rm sp}$ fills the special form.
The point of the special form vanishes on every pair, so by \cref{app:PA:lem12}(iii) every element of $\mathcal T_{\rm pr}$ is invisible at the special form.
The point of the pair form $m$ takes the values $(1,1)$ on $J_i$ if $i=m$, the values $(\alpha_m,\alpha'_m)$ on $J_i$ if $i=m^+$, and $(0,0)$ on the other pairs.
By \cref{app:PA:lem12}(iii) the image of $\Theta\in\mathcal T_{\rm pr}$ at the pair form $m$ is
\[
\phi_{1,1}\bigl(\vartheta^{(m)}\bigr)\,[\epsilon_{J_m}]_m+\phi_{\alpha_m,\alpha'_m}\bigl(\vartheta^{(m^+)}\bigr)\,[\epsilon_{J_{m^+}}]_m,
\]
where $\vartheta^{(i)}$ is the block of $\Theta$ on $J_i\times J_i$.
By (C2) and (C3) the argument at the end of the proof of \cref{app:PA:lem11} applies word for word, and $\mathcal T_{\rm pr}$ fills the pair forms.
By \cref{app:PA:lem3}, with $R_1$ the special form, $\mathcal T_1=\mathcal T_{\rm sp}$, $R_2$ the pair forms and $\mathcal T_2=\mathcal T_{\rm pr}$, the space $\mathcal T_{\rm sp}+\mathcal T_{\rm pr}\subseteq\mathcal T_{\rm in}$ fills the free forms.
\end{proof}

\begin{proposition}\label{app:PA:prop4}
Let $e\ge7$ be odd and $h=\binom e2-2$.
There are points $w^{(0)},\dots,w^{(s)}$ such that, for the list consisting of these points and of the points $\mathbf 1_{uy}$ of all cross edges, the differential of $\Phi$ at $(w,I,I)$ is onto.
\end{proposition}

\begin{proof}
For $0\le n<n'\le s$ let $U_{nn'}\subseteq X$ be the set of lists at which $\mathcal T_{nn'}$ fills the forms in $R_{nn'}$, and let $U_{\rm free}\subseteq X$ be the set of lists at which $\mathcal T_{\rm in}$ fills the free forms.
These sets are open by \cref{app:PA:lem4}.
They are nonempty by \cref{app:PA:lem13} for $1\le n<n'$, by \cref{app:PA:lem14} for $n=0$, and by \cref{app:PA:lem15}.
By \cref{app:PA:lem4} they have a common point, and we take the free points there.
The points of the cross forms have unit denominators at every list.
By \cref{app:PA:lem12}(ii), every element of $\mathcal T_{nn'}$ is invisible at the cross forms of the other pairs of blocks, and every element of $\mathcal T_{\rm in}$ is invisible at all cross forms.
\Cref{app:PA:lem3}, applied to the sets $R_{nn'}$ with the spaces $\mathcal T_{nn'}$, in any order, followed by the free forms with the space $\mathcal T_{\rm in}$, shows that the sum of all these spaces, which is $\mathrm M_e(F)$, fills all forms.
\end{proof}

For $e=3$ the construction has no pairs, and only the special form remains.

\begin{lemma}\label{app:PA:lem-e3}
Let $e=3$ and $h=1=\binom32-2$, and let the single point be $\mathbf 1_{\{2,3\}}$.
Then the differential of $\Phi$ at $(w,I,I)$ is onto.
\end{lemma}

\begin{proof}
Here $Q_1=\Delta_{23}$, so $S=F\Delta_{23}$, and $\rho_1(S)=F\epsilon_{23}$ by \cref{app:PA:lem5}(ii).
The quotient $F^E/\rho_1(S)$ has dimension two, with basis $[\epsilon_{12}]_1$, $[\epsilon_{13}]_1$.
By \cref{app:PA:lem6} a matrix $\Theta$ whose only nonzero entries are $\Theta_{12}$ and $\Theta_{13}$ has the image $\Theta_{13}[\epsilon_{12}]_1+\Theta_{12}[\epsilon_{13}]_1$, which is any element of the quotient.
So $\mathrm M_3(F)$ fills the form, by \cref{app:PA:lem2,app:PA:lem5}.
\end{proof}

\begin{proof}[Proof of \cref{app:PA:band}]
Write $h=\binom e2+k$; the hypothesis says that $-2\le k\le e$, since $D_e=\binom e2+e$.
If $k\ge0$, \cref{app:PA:prop1} applies with $c=e-k$.
If $k=-1$, then $h\ge1$ forces $e\ge3$, and \cref{app:PA:prop2} applies.
If $k=-2$, then $h\ge1$ forces $e\ge3$.
For even $e\ge4$ \cref{app:PA:prop3} applies, for odd $e\ge7$ \cref{app:PA:prop4} applies, and for $e=3$ \cref{app:PA:lem-e3} applies.
The remaining value $e=5$ gives $(e,h)=(5,8)$, which is excluded.
So the theorem holds for every $e\ge1$ and every $h$ in the range, up to $h=D_e$.
\end{proof}

\subsection{The certified pairs}\label{sec:app:PA:pairs}

For the six pairs of list (c) we evaluate the differential at explicit points and compute exact ranks.
A nonzero integer minor of full size proves surjectivity in characteristic zero and in every characteristic that does not divide it.
Several such minors whose greatest common divisor is a power of two cover all odd characteristics at once.
One point with coordinates in the field with four elements covers characteristic two.

Let $w$ be a list of points with integer coordinates.
We write $\mathcal J(w)$ for the matrix of the differential of $\Phi$ at $(w,I,I)$ in the standard coordinates.
It has integer entries, $hD_e$ rows and $he+h^2+e^2$ columns.
Its rows are indexed by the triples $(s,i,j)$ with $1\le s\le h$ and $1\le i\le j\le e$, ordered first by $s$ and then lexicographically by $(i,j)$.
Its columns are indexed by the parameters in the following order: the coordinates $w^{(s)}_k$, ordered first by $s$ and then by $k$; the entries $a'_{ss'}$ of $a'$, row by row; and the entries of the transpose $a^{\mathsf T}$, row by row.
So the column of the entry $a_{lk}$ of $a$ is the column with number $he+h^2+(k-1)e+l$.
By \eqref{eq:PA:differential} the entries are as follows.
The column of $w^{(s')}_k$ vanishes outside the rows of the form $s'$, and in the row $(s',i,j)$ its entry is
\[
\delta_{ik}\,w^{(s')}_j+\delta_{jk}\,w^{(s')}_i-\delta_{ik}\delta_{jk}.
\]
The column of $a'_{ss'}$ vanishes outside the rows of the form $s$, and in the row $(s,i,j)$ its entry is $Q(w^{(s')})_{ij}$.
The column of $a_{lk}$ has in the row $(s,i,j)$ the entry
\[
\delta_{ik}\,Q\bigl(w^{(s)}\bigr)_{lj}+\delta_{jk}\,Q\bigl(w^{(s)}\bigr)_{il};
\]
this is $\Theta Q_s+Q_s\Theta^{\mathsf T}$ for the matrix $\Theta=\dot a^{\mathsf T}$ with the single entry $1$ at $(k,l)$.
For a list of points with coordinates in a field the same formulas define $\mathcal J(w)$ over that field.

The computation provides the following data for each pair $(e,h)$ of list (c).
Firstly, there are lists $w_1,\dots,w_m$ of $h$ points with integer coordinates between $-3$ and $3$, where $m$ is between $2$ and $4$.
Secondly, for each list $w_k$ there is a set $C_k$ of $hD_e$ columns.
Let $d_k$ be the determinant of the square submatrix of $\mathcal J(w_k)$ formed by all rows and by the columns in $C_k$, taken in increasing order.
The integers $d_k$ are computed exactly.
They are all nonzero, and their greatest common divisor is a power $2^\nu$ of two.
Thirdly, there is a list $w_*$ of $h$ points with coordinates in the field $\F_4=\{0,1,\omega,\omega^2\}$, where $\omega^2=\omega+1$, such that $\mathcal J(w_*)$ has rank $hD_e$ over $\F_4$.
\Cref{tab:PA:certificates} summarizes these data.

\begin{table}[htbp]
\centering
\begin{tabular}{@{}lrrrlrr@{}}
\toprule
$(e,h)$ & $hD_e$ & columns & $m$ & exponent of $2$ in $d_1,\dots,d_m$ & $\nu$ & rank over $\F_4$\\
\midrule
$(4,4)$ & $40$ & $48$ & $4$ & $13,\ 10,\ 20,\ 14$ & $10$ & $40$\\
$(5,4)$ & $60$ & $61$ & $2$ & $18,\ 54$ & $18$ & $60$\\
$(5,6)$ & $90$ & $91$ & $3$ & $60,\ 20,\ 24$ & $20$ & $90$\\
$(5,7)$ & $105$ & $109$ & $3$ & $38,\ 43,\ 27$ & $27$ & $105$\\
$(5,8)$ & $120$ & $129$ & $2$ & $41,\ 16$ & $16$ & $120$\\
$(6,13)$ & $273$ & $283$ & $3$ & $47,\ 39,\ 95$ & $39$ & $273$\\
\bottomrule
\end{tabular}
\caption{The exact certificates for the pairs of list (c). The number of columns of $\mathcal J(w)$ is $he+h^2+e^2$, $m$ is the number of integer lists, $2^\nu$ is the greatest common divisor of the selected minors $d_1,\dots,d_m$, and the last column is the rank of $\mathcal J(w_*)$ over the field with four elements.}
\label{tab:PA:certificates}
\end{table}

\begin{proof}[Proof of \cref{app:PA:pairs}]
Let $F$ be algebraically closed of characteristic $p\ge0$.
Since $\Phi$ has integer coefficients, for an integer list $w$ the matrix of the differential of $\Phi$ over $F$ at $(w,I,I)$ is the image of $\mathcal J(w)$ in $F$, and its minors are the images of the integer minors.
Suppose first that $p\ne2$.
If $p=0$, every $d_k$ has nonzero image in $F$.
If $p$ is odd, then $p$ does not divide $\gcd(d_1,\dots,d_m)=2^\nu$, so $p$ does not divide some $d_k$, and the image of this $d_k$ in $F$ is nonzero.
In both cases the differential at $(w_k,I,I)$ has a nonzero minor of size $hD_e$, so it is onto.
Suppose now that $p=2$.
The field $F$ contains a subfield with four elements, which we identify with $\F_4$, and then $w_*$ is a list of points of $F^e$.
The rank of $\mathcal J(w_*)$ does not change when the field is enlarged from $\F_4$ to $F$, so the differential at $(w_*,I,I)$ is onto.
\end{proof}

For the pair $(4,4)$ the data are small, and we print them in full.
The four integer lists are the following, with the points $w^{(1)},\dots,w^{(4)}$ as rows:
\[
w_1=\begin{pmatrix}-2&1&2&2\\0&1&-2&3\\0&-2&3&-1\\1&1&-2&-1\end{pmatrix},\quad
w_2=\begin{pmatrix}-3&3&-1&-2\\2&-2&-1&-1\\-1&-1&3&2\\-2&3&-1&-1\end{pmatrix},
\]
\[
w_3=\begin{pmatrix}-2&2&2&1\\-1&3&1&3\\-3&3&-1&-2\\3&0&-2&2\end{pmatrix},\quad
w_4=\begin{pmatrix}-1&1&0&-2\\0&3&-3&-1\\1&2&1&-2\\-1&-1&3&1\end{pmatrix}.
\]
Here $\mathcal J(w)$ has $40$ rows and $48$ columns, sixteen for the point coordinates, sixteen for $a'$ and sixteen for $a$.
For $w_1$ and $w_3$ the selected columns are the first $40$: all columns of the point coordinates and of $a'$, and the columns of the entries $a_{l1}$ and $a_{l2}$, $1\le l\le4$.
For $w_2$ and $w_4$ the column of $a_{42}$ is replaced by the column of $a_{23}$.
The determinants are
\begin{align*}
d_1&=-1830791208960=-2^{13}\cdot3^{2}\cdot5\cdot7\cdot307\cdot2311,\\
d_2&=-761694457216000=-2^{10}\cdot5^{3}\cdot7\cdot11\cdot77282311,\\
d_3&=30164232172628606976=2^{20}\cdot3^{5}\cdot7^{2}\cdot11\cdot29\cdot43\cdot176129,\\
d_4&=2401940137033728=2^{14}\cdot3^{7}\cdot67033741,
\end{align*}
where all displayed factors are prime.
An odd prime that divides all four determinants divides $d_4$, so it is $3$ or $67033741$; but $3$ does not divide $d_2$, and $67033741$ does not divide $d_1$.
Hence $\gcd(d_1,d_2,d_3,d_4)=2^{10}$.
The list over $\F_4$ is
\[
w_*=\begin{pmatrix}0&1&1&\omega\\1&\omega&1&\omega\\ \omega^2&\omega^2&0&\omega^2\\1&1&\omega&1\end{pmatrix}.
\]

\begin{remark}\label{app:PA:rem2}
The data for all six pairs are in two files of the source package, in the directory \texttt{28\_round4\_sources}:
\begin{itemize}
\item \texttt{continuation\_round4\_cubezero\_certificates.json}, for the pairs with $e\le5$;
\item \texttt{continuation\_round4\_cubezero\_e6\_certificates.json}, for the pair $(6,13)$.
\end{itemize}
For each pair they contain the integer lists $w_k$, the selected columns $C_k$ numbered from $0$ in the order described above, the determinants $d_k$ as decimal integers, the greatest common divisor of $d_1,\dots,d_k$ after each list, and the list $w_*$.
In the list $w_*$ an element $a_0+a_1\omega$ of $\F_4$ is written as the integer $a_0+2a_1$, and the modulus $\omega^2+\omega+1$ is written as the integer $7$.
The files also contain certificates of the same kind for the pairs $(4,5)$, $(5,9)$ and $(6,14)$, which lie in range (b) and are not used here.
The determinants are exact integers obtained by fraction-free Gaussian elimination, and the ranks over $\F_4$ are obtained by Gaussian elimination over $\F_4$; no floating-point arithmetic is involved.
The points were found by a random search, and the proof uses only the listed determinants and ranks.
The computation proves the surjectivity of the differential for these six pairs and for no other pair.
In particular it gives no information about the pairs below range (b) that are not in list (c), such as $(4,3)$ or $(5,5)$.
\end{remark}

\section{One top direction: complete proofs}\label{sec:app:PB}

This appendix completes the proof of \cref{src:15.2}, the theorem on structural laws of type $(1,e,D_e-c,1)$.
In \cref{sec:src:15} the positive statements of that theorem were proved in outline only.
The outline described the points on products of curves from which the laws are obtained, and it left out the proof that these points reach the generic law in every characteristic.
Here all the arguments are given.

The appendix has three parts.
\Cref{sec:app:PB1} treats the main band $0\le c\le\lfloor2e/3\rfloor$.
It proves part (i) of the theorem, and on the same band the structural version (iii) and the smoothability (iv).
\Cref{sec:app:PB2} proves the further rows of part (ii), where $c=\lfloor2e/3\rfloor+1$, and the additional pairs $(e,c)$ of \cref{tab:S08:one-top-pairs}.
\Cref{sec:app:PB3} treats the cleaving deformation of \cref{src:15.2:lem1}, the monotone implications between different values of $c$ that follow from it, and the negative range of part (vi).

We use the notation and the conventions of \cref{sec:src:15.1} throughout.
A structural law of type $(1,e,h,1)$ over a ring $A$ is written $A1\oplus V\oplus W\oplus L$ with $L=A\ell$; its graded quadratic product is $\beta\colon\Sym^2V\to W$, its pairing is $\mu\colon W\to\Hom(V,L)$, and $c=D_e-h$.
The cubic map $\mu\beta$ is regarded as a linear form on the cubic forms, with values in $A$, by means of the basis $\ell$ of $L$.
All symmetric powers are spaces of polynomials in the usual sense: a linear form on $\Sym^3V$ is given by its values on the monomials of degree three, and no multinomial coefficient is divided out.
This matters in characteristics two and three.

\subsection{The band up to two thirds of the embedding dimension}\label{sec:app:PB1}

This subsection proves the positive statements of \cref{src:15.2} for the main band, that is, for $0\le c\le\lfloor2e/3\rfloor$.
There are three of them, and we state them at once.
The first is part (i) of \cref{src:15.2}.
Normalized laws and their active rank were defined in \cref{src:15.2:def1}.

\begin{theorem}\label{app:PB1:band}
Let $e\ge1$ and $0\le c\le\lfloor 2e/3\rfloor$, and put $h=D_e-c$.
Let $A$ be a nonzero commutative ring, and let $C$ be a normalized law of type $(1,e,h,1)$ over $A$ whose pairing has active rank $k$, where $1\le k\le\min(e,h)$.
Then $C$ has optimal multiplication rate over $A$, that is,
\[
\tR_A\bigl(M_C^{(m)}\bigr)=e+D_e-c+2\qquad\text{for every fixed }m\ge3 .
\]
\end{theorem}

For $c\le\lfloor2e/3\rfloor$ we have $c\le e-1$, hence $h\ge D_e-e+1=\binom e2+1\ge e$.
So $\min(e,h)=e$, and the active rank in the theorem is any integer from $1$ to $e$.
The case of active rank zero, in which the pairing vanishes, is discussed in \cref{app:PB1:gap1}.

The second statement is part (iii) on the same band.
It replaces the normal form of the pairing by two conditions on the quadratic product.

\begin{theorem}\label{app:PB1:structural}
Let $e\ge1$ and $0\le c\le\lfloor 2e/3\rfloor$.
Let $A$ be a nonzero commutative ring, and let $C$ be a structural law of type $(1,e,D_e-c,1)$ over $A$ that has onto quadratic product and satisfies the condition of independent consequences of \cref{src:15.1:def2}.
Then $C$ has optimal multiplication rate over $A$.
The pairing and the top corrections of $C$ are arbitrary.
\end{theorem}

The third statement is part (iv) on the same band.

\begin{theorem}\label{app:PB1:smoothable}
Let $e\ge1$ and $0\le c\le\lfloor 2e/3\rfloor$.
Every finite local algebra over a field whose radical Hilbert function is $(1,e,D_e-c,1)$ is geometrically smoothable.
\end{theorem}

The rows of part (ii) of \cref{src:15.2}, with one more quadratic relation, are the subject of \cref{sec:app:PB2}.

The proofs have a common core and three short ends.
The core concerns the simplest laws of the given type, which we call graded.
In a graded law the quadratic product is onto and the top corrections are zero, so that the law is given by its quadratic relations and by its cubic map.
We show that the universal graded law is the fiber at $t=0$ of a family of algebras over a ring $P[t]$ which is split when $t$ is inverted, and that the coefficient ring $U$ of the universal graded law is contained in $P$ as a subring that is pure as an abelian group.
The Laurent specialization lemma, \cref{src:14.9:lem1}, and descent along such extensions, \cref{src:2.5}, then give the rate.
The family comes from $n=e+D_e-c+2$ points on a variety cut out by $c$ quadrics, with weights whose moments of order at most two vanish.
This is the method of the proof of \cref{src:15.1}, with points that now lie on a variety cut out by quadrics.

What has to be supplied is a configuration of points, in every characteristic, at which the cubic functions on the variety are separated by their values and their first derivatives.
For $e/2<c\le2e/3$ we take the points on products of the curves $xz=1$ and $\{xz=1,\ wz=x^2+x\}$, and for $c\le e/2$ on products of hyperbolas and of an affine space.
The separation is proved by an induction on the number of coordinates on which a function depends.
For the products that involve the second curve the induction rests on nine linear systems of fixed size, whose ranks are certified in every characteristic by exact computation.
For products of hyperbolas and affine spaces no computation is used.

The ends are the passages from graded laws to the laws of the three theorems.
A normalized law becomes graded after a change of basis that is defined over a localization of the universal coefficient ring, and the localization is pure because the inverted element is nonzero modulo every prime.
For a law with onto quadratic product and independent consequences the top corrections are removed by a shift of the generators, again over a pure extension.
Over a field every local algebra of the given Hilbert function is a normalized law, and smoothability follows because the smoothable laws form a closed set.

The subsection is organized as follows.
We define graded laws and their charts, then prove the descent from a configuration of points (\cref{app:PB1:descent}).
Three paragraphs construct the configurations (\cref{app:PB1:grids,app:PB1:torus,app:PB1:free}), and \cref{app:PB1:chartrate} collects the result for graded laws.
The last three paragraphs prove \cref{app:PB1:band,app:PB1:structural,app:PB1:smoothable}.

\subsubsection{Notation}\label{sec:app:PB1:notation}

The integers $e\ge1$ and $c\ge0$ are fixed, with $c\le e-1$; the condition $c\le\lfloor2e/3\rfloor$ will be imposed only where it is used.
We put $h=D_e-c$ and
\[
n_2=1+e+D_e-c,\qquad n_3=n_2+C_e-ce,\qquad n=n_2+1=e+D_e-c+2 .
\]
So $n$ is the length of a law of type $(1,e,h,1)$.
The number of monomials of degree at most two in $e$ variables is $1+e+D_e$, and the number of monomials of degree at most three is $1+e+D_e+C_e$.
Thus $n_2$ is the first number less $c$, and $n_3$ is the second number less $c(e+1)$.
They will be the dimensions of the spaces of functions of degree at most two and at most three on a variety that is cut out by $c$ quadrics in general position.

The letters $x_1,\dots,x_e$ denote variables, and also a basis of the first layer $V$ of a law.
For a ring $B$ we write $S_d(B)$ for the free $B$-module of forms of degree $d$ in $x_1,\dots,x_e$ with coefficients in $B$.
For a structural law over $B$ we have $\Sym^2V=S_2(B)$ and $\Sym^3V=S_3(B)$.
We write $M_d$ for the set of monomials of degree $d$, which is a basis of $S_d(B)$, and $M_{\le d}$ for the set of monomials of degree at most $d$.

\subsubsection{Graded laws and charts}\label{sec:app:PB1:charts}

Let $C=B1\oplus V\oplus W\oplus B\ell$ be a structural law over a ring $B$ whose quadratic product $\beta$ is onto and whose top corrections vanish.
Then $W$ is identified with $S_2(B)/\ker\beta$, the product of two elements of $V$ is the class of their product as polynomials, and the product of $x\in V$ with the class of $q\in S_2(B)$ is $\Phi(xq)\ell$, where $\Phi=\mu\beta$ is the cubic map.
So the law is given by the module $K=\ker\beta$ of quadratic relations and by the linear form $\Phi$ on $S_3(B)$, which vanishes on the products $xq$ with $x\in V$ and $q\in K$.
To form universal families we write $K$ and $\Phi$ in coordinates.
This requires a choice of pivots, which we now describe.

\begin{definition}\label{app:PB1:chart}
A chart is a pair $\sigma=(\mathcal P,\mathcal C)$ that consists of a set $\mathcal P=\{p_1,\dots,p_c\}$ of $c$ monomials of degree two, listed in a fixed order, and of a set $\mathcal C$ of $ce$ monomials of degree three.
The elements of $\mathcal P$ are called the quadratic pivots and those of $\mathcal C$ the cubic pivots of the chart.

Let $B$ be a ring and let $q=(q_{a,m})$ be a family of elements of $B$ indexed by $1\le a\le c$ and $m\in M_2\setminus\mathcal P$.
We put
\[
Q_a=p_a+\sum_{m\in M_2\setminus\mathcal P}q_{a,m}\,m\ \in S_2(B)\qquad(1\le a\le c).
\]
The $ce$ cubic forms $x_iQ_a$ have a matrix of coefficients with $ce$ rows and $C_e$ columns, the columns being indexed by $M_3$.
We write $\Delta_\sigma(q)\in B$ for the determinant of the square submatrix formed by the columns in $\mathcal C$, the rows and columns being taken in a fixed order.
\end{definition}

The forms $Q_1,\dots,Q_c$ are linearly independent, since $Q_a$ is the only one among them in which $p_a$ occurs.
When $\Delta_\sigma(q)$ is a unit of $B$, the $ce$ forms $x_iQ_a$ are linearly independent in every residue field of $B$.
This is the condition of independent consequences for the module spanned by the $Q_a$.

\begin{lemma}\label{app:PB1:cubic}
Let $\sigma=(\mathcal P,\mathcal C)$ be a chart, let $B$ be a ring, and let $q$ be a family as in \cref{app:PB1:chart} such that $\Delta_\sigma(q)$ is a unit of $B$.
For every family $(\varphi_m)_{m\in M_3\setminus\mathcal C}$ of elements of $B$ there is one and only one linear form $\Phi\colon S_3(B)\to B$ such that
\[
\Phi(m)=\varphi_m\quad(m\in M_3\setminus\mathcal C),\qquad \Phi(x_iQ_a)=0\quad(1\le i\le e,\ 1\le a\le c).
\]
\end{lemma}

\begin{proof}
Write $x_iQ_a=\sum_{m\in M_3}\lambda_{(i,a),m}\,m$ with $\lambda_{(i,a),m}\in B$.
The values $\Phi(m)$ for $m\in\mathcal C$ are the unknowns of the system
\[
\sum_{m\in\mathcal C}\lambda_{(i,a),m}\,\Phi(m)=-\sum_{m\in M_3\setminus\mathcal C}\lambda_{(i,a),m}\,\varphi_m\qquad(1\le i\le e,\ 1\le a\le c).
\]
It has $ce$ equations and $ce$ unknowns, and the determinant of its matrix is $\Delta_\sigma(q)$, a unit.
So it has exactly one solution.
\end{proof}

Given $\sigma$, $q$ and $\varphi$ as in the lemma, with the linear form $\Phi$ that they determine, we define an algebra $G_\sigma(q,\varphi)$ over $B$.
It is the free $B$-module with the basis
\[
1,\qquad x_1,\dots,x_e,\qquad [m]\ \ (m\in M_2\setminus\mathcal P),\qquad \ell ,
\]
and with the commutative product for which $1$ is the unit and
\[
x_ix_j=
\begin{cases}
[x_ix_j] & \text{if }x_ix_j\notin\mathcal P,\\[2pt]
-\sum_{m\in M_2\setminus\mathcal P}q_{a,m}\,[m] & \text{if }x_ix_j=p_a,
\end{cases}
\qquad
x_i\,[m]=\Phi(x_im)\,\ell ,
\]
all other products of two basis elements different from $1$ being zero.
We write $V$ for the span of the $x_i$ and $W$ for the span of the $[m]$, and we let $\bar\beta\colon S_2(B)\to W$ be the linear map with $\bar\beta(m)=[m]$ for $m\in M_2\setminus\mathcal P$ and $\bar\beta(Q_a)=0$ for all $a$.
It is well defined and onto, because the monomials outside $\mathcal P$ together with $Q_1,\dots,Q_c$ form a basis of $S_2(B)$, and its kernel is the span of the $Q_a$.
The product of two elements $x,y$ of $V$ is $\bar\beta(xy)$.

\begin{lemma}\label{app:PB1:graded}
Let $\sigma$, $B$, $q$, $\varphi$ and $\Phi$ be as above.
\begin{enumerate}[label=(\roman*)]
\item The algebra $G_\sigma(q,\varphi)=B1\oplus V\oplus W\oplus B\ell$ is a structural law of type $(1,e,D_e-c,1)$ over $B$.
Its quadratic product is $\bar\beta$; it is onto, its kernel has the basis $Q_1,\dots,Q_c$, and the condition of independent consequences holds.
Its top corrections are zero, and its cubic map is $\Phi$.
\item Conversely, let $C=B1\oplus V\oplus W\oplus B\ell$ be a structural law of type $(1,e,D_e-c,1)$ over $B$ and let $x_1,\dots,x_e$ be a basis of $V$.
Suppose that $\beta$ is onto, that the top corrections of $C$ vanish, and that $\ker\beta$ has a basis of the form $Q_1,\dots,Q_c$ as in \cref{app:PB1:chart} for which $\Delta_\sigma(q)$ is a unit of $B$.
Let $\varphi_m$ be the value of the cubic map of $C$ at $m$, for $m\in M_3\setminus\mathcal C$.
Then $C$ is isomorphic to $G_\sigma(q,\varphi)$, by the map that sends $x_i$ to $x_i$, $\beta(m)$ to $[m]$ for $m\in M_2\setminus\mathcal P$, and $\ell$ to $\ell$.
\end{enumerate}
\end{lemma}

\begin{proof}
(i) Every $f\in S_2(B)$ can be written as $f=f'+\sum_ad_aQ_a$ with $d_a\in B$ and $f'$ a combination of monomials outside $\mathcal P$.
Then $\bar\beta(f)=\bar\beta(f')$ is the combination of the $[m]$ with the coefficients of $f'$, and for every $i$
\[
x_i\,\bar\beta(f)=\Phi(x_if')\,\ell=\Phi\Bigl(x_if-\sum_ad_a\,x_iQ_a\Bigr)\ell=\Phi(x_if)\,\ell ,
\]
because $\Phi$ vanishes on the forms $x_iQ_a$.
Hence the pairing $\mu\colon W\to\Hom(V,B\ell)$ of the product satisfies $\mu(\bar\beta(f))(x)=\Phi(xf)\ell$ for $x\in V$ and $f\in S_2(B)$.
The trilinear map $(x,y,z)\mapsto\mu(\bar\beta(xy))(z)=\Phi(xyz)\ell$ is symmetric.
As recalled in \cref{sec:src:15.1}, this symmetry is the only condition for the product to be associative, so that $G_\sigma(q,\varphi)$ is a structural law, with quadratic product $\bar\beta$, zero top corrections and cubic map $\Phi$.
The statements on $\bar\beta$ and its kernel were shown before the lemma, and the condition of independent consequences holds because $\Delta_\sigma(q)$ is a unit.

(ii) Since $\beta$ is onto with kernel spanned by the $Q_a$, and the monomials outside $\mathcal P$ together with the $Q_a$ form a basis of $S_2(B)$, the elements $\beta(m)$ with $m\in M_2\setminus\mathcal P$ form a basis of $W$.
The top corrections vanish, so $x_ix_j=\beta(x_ix_j)$ in $C$.
For a pivot this gives $x_ix_j=\beta(p_a)=-\sum_mq_{a,m}\beta(m)$.
Let $\Phi'$ be the cubic map of $C$, a linear form on $S_3(B)$ with $x\,\beta(f)=\Phi'(xf)\ell$ for $x\in V$ and $f\in S_2(B)$.
It vanishes on the forms $x_iQ_a$, and $\Phi'(m)=\varphi_m$ for $m\notin\mathcal C$, so $\Phi'=\Phi$ by \cref{app:PB1:cubic}.
The products of the basis $1$, $x_i$, $\beta(m)$, $\ell$ of $C$ are therefore those of the corresponding basis of $G_\sigma(q,\varphi)$.
\end{proof}

We call the algebras $G_\sigma(q,\varphi)$ the graded laws of the chart $\sigma$.
They are all obtained from one of them.
Let $q_{a,m}$ and $\varphi_m$ now be indeterminates, and put
\[
U_\sigma=\Z\bigl[q_{a,m}\bigr]\bigl[\Delta_\sigma(q)^{-1}\bigr]\bigl[\varphi_m\bigr],
\]
with $1\le a\le c$, $m\in M_2\setminus\mathcal P$ for the first family and $m\in M_3\setminus\mathcal C$ for the second.
The universal graded law of the chart is $G_\sigma=G_\sigma(q,\varphi)$ over $U_\sigma$.
Every graded law of the chart over a ring $B$ is the base change of $G_\sigma$ along the homomorphism $U_\sigma\to B$ given by its parameters.
The ring $U_\sigma$ is a localization of a polynomial ring over $\Z$.
It is the zero ring when the polynomial $\Delta_\sigma(q)$ is zero, and then the chart has no graded laws.
For a prime $p$ the ring $U_\sigma/pU_\sigma$ is a domain or zero.

When $c=0$ there are no pivots, $\Delta_\sigma=1$, the ring $U_\sigma$ is the polynomial ring $\Z[\varphi_m:m\in M_3]$, and the graded laws are the laws with $x_ix_j=[x_ix_j]$ and $x_i[x_jx_k]=\Phi(x_ix_jx_k)\ell$ for an arbitrary linear form $\Phi$ on cubic forms.

\subsubsection{From a configuration of points to the rate}\label{sec:app:PB1:descent}

We now say which configurations of points are needed, and we prove that their existence in every characteristic gives the rate of all graded laws.
The configurations live on a variety $X$ cut out by $c$ polynomials of degree at most two.
On $X$ the monomials of degree at most three satisfy the relations that come from the $c$ equations, and the graded laws arise from $X$ when these are the only relations and when the points of the configuration distinguish all the functions of degree at most three by their values and first derivatives.

Let $F$ be an algebraically closed field.
For a subset $X$ of $F^e$ and an integer $d\ge0$ we write $J_d(X)$ for the vector space of the functions on $X$ that are restrictions of polynomials of degree at most $d$.
We fix a set $I\subseteq\{1,\dots,e\}$ of $e-c$ indices and call the coordinates $x_i$ with $i\in I$ free and the others dependent; $I'$ denotes the complement of $I$.
For a point $\xi\in F^e$ we write $\xi_I\in F^I$ and $\xi_{I'}\in F^{I'}$ for its free and its dependent coordinates.
The set $I$ does not depend on the field.

\begin{definition}\label{app:PB1:config}
A separating configuration for $(e,c)$ over $F$ consists of polynomials $f_1,\dots,f_c\in F[x_1,\dots,x_e]$ of degree at most two, with set of common zeros $X\subseteq F^e$, and of points $\xi_1,\dots,\xi_{n_2}$ of $X$, not necessarily distinct, with the following properties.
\begin{enumerate}[label=(\alph*)]
\item Let $Q'_a$ be the homogeneous part of degree two of $f_a$.
The forms $Q'_1,\dots,Q'_c$ are linearly independent, and the $ce$ cubic forms $x_iQ'_a$ are linearly independent.
\item There are a subset $T$ of $F^I$, the complement of a union of coordinate hyperplanes, and a map $\zeta\colon T\to F^{I'}$ whose components are Laurent polynomials, such that $X$ is the graph of $\zeta$:
\[
X=\{\xi\in F^e:\ \xi_I\in T,\ \xi_{I'}=\zeta(\xi_I)\}.
\]
At every point of $X$ the square matrix $(\partial f_a/\partial x_i)$, with $1\le a\le c$ and $i\in I'$, is invertible.
\item $\dim J_2(X)\ge n_2$ and $\dim J_3(X)\ge n_3$.
\item If a function $g\in J_3(X)$ vanishes at each of the points $\xi_1,\dots,\xi_{n_2}$ together with its first derivatives along $X$, then $g=0$.
\end{enumerate}
\end{definition}

Condition (d) uses (b) in the following way.
The projection to the free coordinates is a bijection from $X$ to $T$.
Through it a function in $J_d(X)$ becomes a Laurent polynomial in the free coordinates, and its first derivatives along $X$ are the $e-c$ partial derivatives of this Laurent polynomial.
The set $T$ is irreducible, and a Laurent polynomial that vanishes at all points of $T$ is zero, because $F$ is infinite.
When $c=0$ there are no polynomials $f_a$, all coordinates are free, and $X=T=F^e$.
We say that the points $\xi_1,\dots,\xi_{n_2}$ separate $J_3(X)$ to first order if (d) holds.
If a list of fewer than $n_2$ points has this property, then it can be completed to a list of $n_2$ points by repeating one of them.

\begin{proposition}\label{app:PB1:descent}
Let $0\le c\le e-1$.
Suppose that, for one choice of the set $I$ of free indices, there is a separating configuration for $(e,c)$ over every algebraically closed field.
Let $\sigma$ be a chart.
\begin{enumerate}[label=(\roman*)]
\item The universal graded law $G_\sigma$ has multiplication rate at most $n$ over $U_\sigma$.
Consequently every graded law of the chart $\sigma$ over a nonzero commutative ring has optimal multiplication rate.
\item Over an algebraically closed field every graded law of the chart $\sigma$ is smoothable.
\end{enumerate}
\end{proposition}

The proof builds a ring $P_\sigma$ that contains the coefficients of $c$ polynomials of degree at most two, the coordinates of $n$ points on their common zeros, and one weight.
Over $P_\sigma$ the function algebra of the $n$ points degenerates to a graded law of the chart, by the scaling used in the proof of \cref{src:15.1}.
The parameters of this graded law define a homomorphism $U_\sigma\to P_\sigma$, and the work is to show that it is injective modulo every prime.
We do this at a separating configuration, where the differential of the parameters can be computed.
The differential in the directions that move the quadrics is onto the parameters $q$.
The differential in the directions that move the points along a fixed variety, and the weight, is onto the cubic parameters; this is where the separation of $J_3(X)$ is used.

\begin{proof}
We assume that $U_\sigma$ is not the zero ring; otherwise there is nothing to prove.

\smallskip\noindent
Step 1 (the ring of quadrics, points and a weight).
Let $R^0$ be the polynomial ring over $\Z$ in the following indeterminates: coefficients $\alpha_{a,m}$ for $1\le a\le c$ and $m\in M_{\le2}$, free coordinates $\xi_{j,i}$ for $1\le j\le n$ and $i\in I$, and a weight $\omega$.
Let $R^1$ be the polynomial ring over $R^0$ in dependent coordinates $\xi_{j,i}$ for $1\le j\le n$ and $i\in I'$.
Put
\[
f_a=\sum_{m\in M_{\le2}}\alpha_{a,m}\,m,\qquad \xi_j=(\xi_{j,1},\dots,\xi_{j,e})\in(R^1)^e,\qquad
\mathcal J_j=\det\Bigl(\frac{\partial f_a}{\partial x_i}(\xi_j)\Bigr)_{1\le a\le c,\ i\in I'} ,
\]
and let
\[
P^\natural=R^1\big/\bigl(f_a(\xi_j):\ 1\le a\le c,\ 1\le j\le n\bigr)\ \bigl[(\mathcal J_1\cdots\mathcal J_n)^{-1}\bigr].
\]
Thus $P^\natural$ is the ring of $c$ polynomials of degree at most two and of $n$ points on their common zeros at which the equations can be solved for the dependent coordinates.
It is presented over $R^0$ by $cn$ equations in $cn$ variables, and the determinant of the matrix of partial derivatives of the equations with respect to these variables is $\mathcal J_1\cdots\mathcal J_n$, which is invertible.
A presentation of this kind, with as many equations as variables and an invertible Jacobian determinant, is \'etale \cite{Stacks}; so $P^\natural$ is \'etale over $R^0$.
In particular it is flat over $R^0$, hence flat over $\Z$, so $P^\natural$ and all its localizations are torsion-free abelian groups.

The following elements depend on the chart $\sigma=(\mathcal P,\mathcal C)$.
Let $\pi_\sigma$ be the determinant of the matrix $(\alpha_{a,p_b})_{1\le a,b\le c}$ of the coefficients of the $f_a$ on the quadratic pivots.
Where $\pi_\sigma$ is invertible, multiplying $(f_1,\dots,f_c)$ by the inverse of this matrix gives polynomials
\[
\tilde f_a=Q_a+r_a,\qquad Q_a=p_a+\sum_{m\in M_2\setminus\mathcal P}q_{a,m}\,m,\qquad \deg r_a\le1 ,
\]
which defines elements $q_{a,m}$ and forms $Q_a$ as in \cref{app:PB1:chart}.
The polynomials $\tilde f_a$ vanish at the points $\xi_j$.
We call the $n_2$ monomials of $\mathcal B_2=M_{\le2}\setminus\mathcal P$ the lower monomials of the chart, and we let $E_\sigma$ be the square matrix $(m(\xi_j))$ with $1\le j\le n_2$ and $m\in\mathcal B_2$.
Finally
\[
P_\sigma=P^\natural\bigl[(\omega\,\pi_\sigma\,\det E_\sigma\,\Delta_\sigma(q))^{-1}\bigr].
\]
Over $P_\sigma$ we define weights $\omega_1,\dots,\omega_n$: we put $\omega_n=\omega$, and we let $\omega_1,\dots,\omega_{n_2}$ be the solution of the linear system
\[
\sum_{j=1}^{n_2}\omega_j\,m(\xi_j)=-\omega\,m(\xi_n)\qquad(m\in\mathcal B_2),
\]
whose matrix is the transpose of $E_\sigma$.
Then
\begin{equation}\label{eq:PB1:moments}
\sum_{j=1}^{n}\omega_j\,f(\xi_j)=0\qquad\text{for every polynomial $f$ of degree at most two with coefficients in $P_\sigma$.}
\end{equation}
For $f\in\mathcal B_2$ this is the definition of the weights.
For a pivot $p_a$ the equations $\tilde f_a(\xi_j)=0$ express $p_a(\xi_j)$ as a combination of the numbers $m(\xi_j)$ with $m\in\mathcal B_2$, and the coefficients of the combination do not depend on $j$.
The sums in \eqref{eq:PB1:moments} are the moments of order at most two of the weighted points.
The moments of order three define a linear form
\[
\Phi\colon S_3(P_\sigma)\to P_\sigma,\qquad \Phi(f)=\sum_{j=1}^{n}\omega_j\,f(\xi_j).
\]
It vanishes on the forms $x_iQ_a$.
Indeed $x_iQ_a=x_i\tilde f_a-x_ir_a$; the first term vanishes at all the points and the second has degree at most two, so \eqref{eq:PB1:moments} applies.
We obtain a homomorphism
\[
\kappa_\sigma\colon U_\sigma\to P_\sigma,\qquad q_{a,m}\mapsto q_{a,m},\qquad \varphi_m\mapsto\Phi(m)\quad(m\in M_3\setminus\mathcal C).
\]
By the uniqueness in \cref{app:PB1:cubic}, the graded law $G_\sigma\otimes_{U_\sigma}P_\sigma$ is the law $G_\sigma(q,\varphi)$ over $P_\sigma$ whose linear form is the moment form $\Phi$.

\smallskip\noindent
Step 2 (the degeneration).
Consider the split algebra $P_\sigma^{\,n}$ of functions on the $n$ labels.
For a polynomial $f$ with coefficients in $P_\sigma$ let $\operatorname{ev}(f)=(f(\xi_1),\dots,f(\xi_n))$ be its vector of values, so that $\operatorname{ev}$ is a homomorphism of rings.
Let $\varepsilon$ be the vector whose last coordinate is $\omega^{-1}$ and whose other coordinates are zero, and let $\Omega(v)=\sum_j\omega_jv_j$ be the weight functional on $P_\sigma^{\,n}$.
The $n$ vectors
\[
\operatorname{ev}(m)\ \ (m\in\mathcal B_2),\qquad \varepsilon
\]
form a basis of $P_\sigma^{\,n}$.
In fact their matrix is block triangular, with the invertible matrix $E_\sigma$ in the first $n_2$ rows and columns, and with the entry $\omega^{-1}$ in the last place of the last column.
The weight functional vanishes on the first $n_2$ of these vectors by \eqref{eq:PB1:moments}, and $\Omega(\varepsilon)=1$.
So the coefficient of $\varepsilon$ in the expansion of a vector $v$ in this basis is $\Omega(v)$.
In particular the vector of values of a polynomial of degree at most two has no component along $\varepsilon$.
If its degree is at most one, it is a combination of $1$ and of the $\operatorname{ev}(x_i)$, since these belong to the basis.

In $P_\sigma[t]^{\,n}$ put
\[
X_i=t\operatorname{ev}(x_i),\qquad Y_m=t^2\operatorname{ev}(m)\quad(m\in M_2\setminus\mathcal P),\qquad \Lambda=t^3\varepsilon .
\]
We compute the products of these elements.
Firstly, $X_iX_j=t^2\operatorname{ev}(x_ix_j)$.
If $x_ix_j$ is not a pivot this is $Y_{x_ix_j}$.
If $x_ix_j=p_a$, then $\operatorname{ev}(p_a)=-\sum_mq_{a,m}\operatorname{ev}(m)-\operatorname{ev}(r_a)$ and therefore
\[
X_iX_j=-\sum_{m\in M_2\setminus\mathcal P}q_{a,m}\,Y_m-t^2\operatorname{ev}(r_a),
\]
where $t^2\operatorname{ev}(r_a)$ is a combination of the $tX_k$ and of $t^2\cdot1$.
Secondly, for $m\in M_2\setminus\mathcal P$ expand the vector of values of the cubic $x_im$ in the basis:
\[
\operatorname{ev}(x_im)=b_0+\sum_kb_k\operatorname{ev}(x_k)+\sum_{m'\in M_2\setminus\mathcal P}b_{m'}\operatorname{ev}(m')+\Phi(x_im)\,\varepsilon ,
\]
with coefficients in $P_\sigma$; the coefficient of $\varepsilon$ is $\Omega(\operatorname{ev}(x_im))=\Phi(x_im)$.
Hence
\[
X_iY_m=t^3b_0+t^2\sum_kb_kX_k+t\sum_{m'}b_{m'}Y_{m'}+\Phi(x_im)\,\Lambda .
\]
Thirdly, the same expansion of $\operatorname{ev}(mm')$ shows that $Y_mY_{m'}=t^4\operatorname{ev}(mm')$ is a combination of $t^4$, of the $t^3X_k$, of the $t^2Y_{m''}$ and of $t\Lambda$.
Finally
\[
\Lambda X_i=t\,x_i(\xi_n)\,\Lambda,\qquad \Lambda Y_m=t^2\,m(\xi_n)\,\Lambda,\qquad \Lambda^2=t^3\omega^{-1}\Lambda .
\]
Consequently the $P_\sigma[t]$-module $\mathcal A$ spanned by $1$, the $X_i$, the $Y_m$ and $\Lambda$ is a subalgebra of $P_\sigma[t]^{\,n}$.
It is free on these $n$ elements, because they form a basis after $t$ is inverted.
After inverting $t$ it is the split algebra $P_\sigma[t,t^{-1}]^{\,n}$, whose multiplication tensors have rank $n$.
At $t=0$ the formulas above become
\[
X_iX_j=Y_{x_ix_j}\ \text{ or }\ -\sum_mq_{a,m}Y_m,\qquad X_iY_m=\Phi(x_im)\Lambda ,
\]
and all other products of the basis elements different from $1$ vanish.
This is the graded law $G_\sigma\otimes_{U_\sigma}P_\sigma$, with $X_i$, $Y_m$, $\Lambda$ in the places of $x_i$, $[m]$, $\ell$.
By the Laurent specialization lemma, \cref{src:14.9:lem1}, this law has multiplication rate at most $n$ over $P_\sigma$.

\smallskip\noindent
Step 3 (a configuration with weights over a field).
Let $F$ be an algebraically closed field, and let $f^0_1,\dots,f^0_c$ and points of $X$ form a separating configuration over $F$.
We adapt a chart to it and improve the points.
By (a) the coefficient matrix of the forms $Q'_a$ has a nonzero minor of size $c$, on a set $\mathcal P_0$ of monomials.
Multiplying by the inverse of the corresponding submatrix we obtain polynomials $\tilde f^0_a=Q^0_a+r^0_a$ that vanish on $X$, where the forms $Q^0_a$ are as in \cref{app:PB1:chart} for $\mathcal P_0$ and $\deg r^0_a\le1$.
The forms $x_iQ^0_a$ span the same space as the forms $x_iQ'_a$, so they are linearly independent, and their coefficient matrix has a nonzero minor of size $ce$, on a set $\mathcal C_0$.
Let $\sigma_0=(\mathcal P_0,\mathcal C_0)$, and put
\[
\mathcal B_2=M_{\le2}\setminus\mathcal P_0,\qquad \mathcal B_3=\mathcal B_2\cup(M_3\setminus\mathcal C_0).
\]
These sets have $n_2$ and $n_3$ elements.
We claim that the restrictions to $X$ of the monomials in $\mathcal B_2$ form a basis of $J_2(X)$, and those of the monomials in $\mathcal B_3$ a basis of $J_3(X)$.
Since $\tilde f^0_a$ vanishes on $X$, the restriction of the pivot $p_a$ is a combination of restrictions of monomials in $\mathcal B_2$.
So $\mathcal B_2$ spans $J_2(X)$.
The $ce$ polynomials $x_i\tilde f^0_a$ vanish on $X$, and the matrix of the coefficients of their cubic parts $x_iQ^0_a$ on $\mathcal C_0$ is invertible.
Hence each monomial of $\mathcal C_0$ is, modulo the span of the $x_i\tilde f^0_a$, a combination of monomials in $M_3\setminus\mathcal C_0$ and of a polynomial of degree at most two.
So $\mathcal B_3$ spans $J_3(X)$.
By (c) both spanning sets are bases.

The points of $X$ correspond to the points of $T$, and lists of $n_2$ points of $X$ correspond to the points of the irreducible variety $T^{n_2}$.
The lists that separate $J_3(X)$ to first order form an open subset of $T^{n_2}$: the condition is that the matrix of the values and first derivatives of the basis $\mathcal B_3$ at the points has rank $n_3$.
This open subset is not empty, by (d).
The lists for which the matrix $(m(\xi_j))$, with $m\in\mathcal B_2$ and $1\le j\le n_2$, is invertible also form an open subset.
It is not empty, because the $n_2$ functions in $\mathcal B_2$ are linearly independent on $X$.
In fact, suppose that $k-1$ of the functions and points $\xi_1,\dots,\xi_{k-1}$ have a nonzero determinant of values.
For a further function, the determinant of size $k$ that includes a new point $\xi_k$, expanded along the row of this point, is a combination of the $k$ functions in which the new function has a nonzero coefficient.
So it is nonzero for a suitable point $\xi_k$, and after $n_2$ steps the whole matrix is invertible.
Two nonempty open subsets of an irreducible variety meet.
We choose points $\xi^0_1,\dots,\xi^0_{n_2}$ of $X$ with both properties.

Let $L_1,\dots,L_{n_2}\in J_2(X)$ be the Lagrange functions of these points, so that $L_j(\xi^0_i)=\delta_{ij}$ and $g=\sum_jg(\xi^0_j)L_j$ for every $g\in J_2(X)$.
Each $L_j$ is a nonzero function on the irreducible set $T$, so there is a point $\xi^0_n\in X$ at which none of them vanishes.
Put
\[
\omega^0_n=1,\qquad \omega^0_j=-L_j(\xi^0_n)\ne0\quad(1\le j\le n_2).
\]
Then $\sum_{j=1}^n\omega^0_jg(\xi^0_j)=0$ for all $g\in J_2(X)$.

The coefficients of the $f^0_a$, the coordinates of the points $\xi^0_1,\dots,\xi^0_n$ and the value $1$ for $\omega$ define a homomorphism $\theta\colon P_{\sigma_0}\to F$.
In fact the equations $f_a(\xi_j)=0$ hold, the determinants $\mathcal J_j$ are nonzero at $\theta$ by (b), and $\pi_{\sigma_0}$, $\det E_{\sigma_0}$ and $\Delta_{\sigma_0}(q)$ are nonzero by the choices made.
The weights of Step 1 take the values $\omega^0_j$ at $\theta$, because they are determined by \eqref{eq:PB1:moments}.

\smallskip\noindent
Step 4 (the differential at the configuration).
We show that $U_{\sigma_0}\otimes F\to P_{\sigma_0}\otimes F$ is injective.
Let $\mathbf s$ be a family of indeterminates, one for each generator of $R^0$: $s_{a,m}$ for $\alpha_{a,m}$, $s_{j,i}$ for $\xi_{j,i}$ with $i\in I$, and $s_\omega$ for $\omega$.
Map $R^0$ to the ring $F[[\mathbf s]]$ of formal power series by sending each generator to the sum of its value at $\theta$ and of its indeterminate.
For each $j$ the $c$ equations $f_a(\xi_j)=0$ have one and only one solution $\xi_{j,i}$, $i\in I'$, in $F[[\mathbf s]]$ with the constant terms $\xi^0_{j,i}$.
The terms of each degree of the solution are determined by those of smaller degree through a linear system whose matrix is the matrix of (b) at $\xi^0_j$.
The elements that are inverted in $P_{\sigma_0}$ have nonzero constant terms.
So we obtain a homomorphism of $F$-algebras
\[
\Theta\colon P_{\sigma_0}\otimes F\to F[[\mathbf s]]
\]
whose constant term is $\theta$.
For $u\in P_{\sigma_0}\otimes F$ let $du$ be the homogeneous part of degree one of $\Theta(u)$, a linear form in the indeterminates $\mathbf s$, and let $d'u$ be the linear form obtained from $du$ by setting all the $s_{a,m}$ equal to zero.

We claim that the linear forms
\begin{equation}\label{eq:PB1:forms}
dq_{a,m}\quad(1\le a\le c,\ m\in M_2\setminus\mathcal P_0),\qquad d\Phi(m)\quad(m\in M_3\setminus\mathcal C_0)
\end{equation}
are linearly independent.
The elements $q_{a,m}$ are the entries of the product of the inverse of the matrix $(\alpha_{a,p_b})$ with the matrix $(\alpha_{b,m})$.
So $dq_{a,m}$ involves only indeterminates $s_{b,m'}$ with $m'\in M_2$, and among those with $m'\notin\mathcal P_0$ it involves only the $s_{b,m}$, with the coefficients of the inverse matrix at $\theta$.
Thus the forms $dq_{a,m}$ are linearly independent, and they vanish when all the $s_{a,m}$ are set to zero.
It remains to show that the forms $d'\Phi(m)$ with $m\in M_3\setminus\mathcal C_0$ are linearly independent, that is, that they define a surjective map from the space of the values of the indeterminates $s_{j,i}$ and $s_\omega$ onto $F^{M_3\setminus\mathcal C_0}$.

When the $s_{a,m}$ are set to zero the quadrics stay equal to the $f^0_a$, and the series $\Theta(\xi_{j,i})$ with $i\in I'$ become the Taylor expansions of the components of $\zeta$ at the point $(\xi^0_j)_I$, by the uniqueness of the solution.
For a polynomial $g\in F[x_1,\dots,x_e]$ the series $\Theta(g(\xi_j))$ then becomes the Taylor expansion at $(\xi^0_j)_I$ of the restriction of $g$ to $X$.
Its part of degree one is
\[
D_jg=\sum_{i\in I}\partial_i(g|_X)(\xi^0_j)\,s_{j,i},
\]
where $\partial_i$ denotes the derivative along $X$ in the free coordinate $x_i$.
Put $\varpi_j=d'\omega_j$, so that $\varpi_n=s_\omega$.
The definition of $\Phi$ and the identity \eqref{eq:PB1:moments} give
\begin{equation}\label{eq:PB1:dphi}
d'\Phi(m)=\sum_{j=1}^n\bigl(\varpi_j\,m(\xi^0_j)+\omega^0_j\,D_jm\bigr)\quad(m\in M_3),\qquad
0=\sum_{j=1}^n\bigl(\varpi_j\,m(\xi^0_j)+\omega^0_j\,D_jm\bigr)\quad(m\in\mathcal B_2).
\end{equation}
Consider the linear map
\[
\mathcal L\colon F^n\times(F^I)^n\to F^{\mathcal B_3},\qquad
\mathcal L(\varsigma,\upsilon)_m=\sum_{j=1}^n\Bigl(\varsigma_j\,m(\xi^0_j)+\omega^0_j\sum_{i\in I}\partial_i(m|_X)(\xi^0_j)\,\upsilon_{j,i}\Bigr).
\]
It is onto.
To see this, let $\lambda\in F^{\mathcal B_3}$ be orthogonal to its image and put $g=\sum_{m\in\mathcal B_3}\lambda_mm$.
Taking $\upsilon=0$ and $\varsigma$ a coordinate vector gives $g(\xi^0_j)=0$ for all $j$.
Taking $\varsigma=0$ and $\upsilon$ a coordinate vector gives $\omega^0_j\,\partial_i(g|_X)(\xi^0_j)=0$, and $\omega^0_j\ne0$ for $j\le n_2$.
So $g|_X$ vanishes at $\xi^0_1,\dots,\xi^0_{n_2}$ together with its first derivatives along $X$.
These points separate $J_3(X)$ to first order, hence $g|_X=0$, and $\lambda=0$ because $\mathcal B_3$ restricts to a basis of $J_3(X)$.

Now let $u\in F^{M_3\setminus\mathcal C_0}$ be given.
Choose $(\varsigma,\upsilon)$ such that $\mathcal L(\varsigma,\upsilon)$ has the components $u_m$ for $m\in M_3\setminus\mathcal C_0$ and the components zero for $m\in\mathcal B_2$.
Give the indeterminates the values $s_{j,i}=\upsilon_{j,i}$ and $s_\omega=\varsigma_n$.
By the second part of \eqref{eq:PB1:dphi} the resulting values of $\varpi_1,\dots,\varpi_{n_2}$ satisfy a linear system with the invertible matrix $(m(\xi^0_j))_{m\in\mathcal B_2,\,j\le n_2}$.
The numbers $\varsigma_1,\dots,\varsigma_{n_2}$ satisfy the same system, because the components of $\mathcal L(\varsigma,\upsilon)$ in $\mathcal B_2$ are zero.
So $\varpi_j$ takes the value $\varsigma_j$ for every $j$, and by the first part of \eqref{eq:PB1:dphi} the form $d'\Phi(m)$ takes the value $\mathcal L(\varsigma,\upsilon)_m=u_m$ for $m\in M_3\setminus\mathcal C_0$.
This proves the surjectivity, and with it the claim on the forms \eqref{eq:PB1:forms}.

The ring $U_{\sigma_0}\otimes F$ is the polynomial ring over $F$ in the $q_{a,m}$ and the $\varphi_m$, localized at $\Delta_{\sigma_0}(q)$.
Let $H$ be a nonzero polynomial in these variables.
Expand $H$ at the point given by the values of the variables at $\theta$, and let $H_d$ be its nonzero homogeneous component of lowest degree $d$ in this expansion.
The series $\Theta(\kappa_{\sigma_0}(H))$ has no terms of degree less than $d$, and its part of degree $d$ is $H_d$ evaluated at the linear forms \eqref{eq:PB1:forms}.
These forms are linearly independent, so they are part of a system of linear coordinates in the indeterminates $\mathbf s$, and $H_d$ evaluated at them is not zero.
Hence $\kappa_{\sigma_0}(H)\ne0$.
Every element of $U_{\sigma_0}\otimes F$ has the form $H/\Delta_{\sigma_0}(q)^N$, and the image of $\Delta_{\sigma_0}(q)$ is a unit, so $U_{\sigma_0}\otimes F\to P_{\sigma_0}\otimes F$ is injective.
The argument is valid in every characteristic.

\smallskip\noindent
Step 5 (all charts).
We still work over $F$, and we show that $U_\sigma\otimes F\to P_\sigma\otimes F$ is injective for the given chart $\sigma$.
Let $\mathfrak G$ be the set of the pairs $(K,\Phi)$ in which $K$ is a subspace of dimension $c$ of $S_2(F)$ whose products $xq$, with $x\in S_1(F)$ and $q\in K$, span a space of dimension $ce$, and $\Phi$ is a linear form on $S_3(F)$ that vanishes on these products.
The subspaces $K$ of this kind form an open subset of the Grassmannian of subspaces of dimension $c$ of $S_2(F)$, which is an irreducible variety, and over this open subset the linear forms $\Phi$ are the fibers of a vector bundle of rank $C_e-ce$.
So $\mathfrak G$ is an irreducible variety.
For a chart $\sigma'$ let $\mathfrak G_{\sigma'}$ be the set of the pairs $(K,\Phi)$ for which $K$ has a basis $Q_1,\dots,Q_c$ as in \cref{app:PB1:chart} with $\Delta_{\sigma'}(q)\ne0$.
It is an open subset of $\mathfrak G$.
By \cref{app:PB1:cubic} the parameters $q$ and $\varphi_m=\Phi(m)$ identify $\mathfrak G_{\sigma'}$ with the set of the homomorphisms $U_{\sigma'}\otimes F\to F$, and $U_{\sigma'}\otimes F$ is its ring of regular functions.
When $\mathfrak G_{\sigma'}$ is not empty it is dense in $\mathfrak G$.

For a chart $\sigma'$ and a homomorphism $\theta'\colon P_{\sigma'}\otimes F\to F$, the leading forms at $\theta'$ of the polynomials $f_a$ span a subspace $K$, and the moment form $\Phi$ at $\theta'$ vanishes on the products $xq$ with $q\in K$.
The pair $(K,\Phi)$ belongs to $\mathfrak G_{\sigma'}$, and it is the point that corresponds to $\theta'\circ\kappa_{\sigma'}$.
Let $\mathfrak D_{\sigma'}\subseteq\mathfrak G_{\sigma'}$ be the set of the pairs obtained in this way.

The set $\mathfrak D_{\sigma_0}$ is dense in $\mathfrak G_{\sigma_0}$.
Indeed, if a function $H\in U_{\sigma_0}\otimes F$ vanishes on $\mathfrak D_{\sigma_0}$, then $\kappa_{\sigma_0}(H)$ vanishes at all homomorphisms $P_{\sigma_0}\otimes F\to F$.
By the Nullstellensatz it is nilpotent, so a power of $H$ is in the kernel of $\kappa_{\sigma_0}$, and $H=0$ by Step 4.
The set $\mathfrak G_{\sigma_0}$ is not empty, hence dense in $\mathfrak G$, and so $\mathfrak D_{\sigma_0}$ is dense in $\mathfrak G$.
If $\mathfrak G_\sigma$ is empty, then $U_\sigma\otimes F=0$ and there is nothing to prove.
Otherwise $\mathfrak G_\sigma$ is a nonempty open subset of $\mathfrak G$, and $\mathfrak D_{\sigma_0}\cap\mathfrak G_\sigma$ is dense in it.

We show that $\mathfrak D_{\sigma_0}\cap\mathfrak G_\sigma\subseteq\mathfrak D_\sigma$.
Let $\theta'$ be a homomorphism $P_{\sigma_0}\otimes F\to F$ whose pair $(K,\Phi)$ lies in $\mathfrak G_\sigma$.
Then $\pi_\sigma$ and $\Delta_\sigma(q)$ are nonzero at $\theta'$.
The vectors of values at the first $n_2$ points of the monomials of $M_{\le2}\setminus\mathcal P$ span the same space as those of the monomials of $M_{\le2}\setminus\mathcal P_0$: both spaces are the space of the vectors of values of all polynomials of degree at most two, since the pivots of either chart can be eliminated by the equations.
This space is $F^{n_2}$, because $\det E_{\sigma_0}\ne0$ at $\theta'$.
Hence $\det E_\sigma\ne0$ at $\theta'$.
The rings $P_{\sigma_0}$ and $P_\sigma$ are localizations of the same ring $P^\natural$, so $\theta'$ is also defined on $P_\sigma\otimes F$.
The weights of the two charts agree at $\theta'$, since in both charts they are the solution of \eqref{eq:PB1:moments} with last weight $\omega$, and this solution is unique.
So the two charts attach the same pair $(K,\Phi)$ to $\theta'$, and this pair lies in $\mathfrak D_\sigma$.

Thus $\mathfrak D_\sigma$ is dense in $\mathfrak G_\sigma$.
An element of the kernel of $U_\sigma\otimes F\to P_\sigma\otimes F$ is a regular function on $\mathfrak G_\sigma$ that vanishes on $\mathfrak D_\sigma$, so it is zero.

\smallskip\noindent
Step 6 (purity and the proof of (i)).
Let $p$ be a prime and let $F$ be an algebraic closure of $\F_p$.
The map $U_\sigma/pU_\sigma\to U_\sigma\otimes F$ is injective, and by Step 5 so is its composite with $U_\sigma\otimes F\to P_\sigma\otimes F$.
This composite factors through $P_\sigma/pP_\sigma$.
Hence $U_\sigma/pU_\sigma\to P_\sigma/pP_\sigma$ is injective.
In the same way, with an algebraic closure of $\Q$ and because $U_\sigma$ is torsion-free, $\kappa_\sigma\colon U_\sigma\to P_\sigma$ is injective.
The ring $P_\sigma$ is torsion-free by Step 1.
By \cref{src:14.8:lem1} the extension $U_\sigma\subseteq P_\sigma$ is pure as an inclusion of abelian groups.
By Step 2 the multiplication tensors of $G_\sigma\otimes_{U_\sigma}P_\sigma$ have asymptotic rank at most $n$ over $P_\sigma$, and \cref{src:2.5} gives the same bound for $G_\sigma$ over $U_\sigma$.
A graded law of the chart over a nonzero ring $B$ is a base change of $G_\sigma$, and base change does not increase the asymptotic rank.
The lower bound is \eqref{eq:src:4.1}.

\smallskip\noindent
Step 7 (smoothability).
Let $F$ be an algebraically closed field.
The structure constants of $G_\sigma$ in the basis $1$, $x_i$, $[m]$, $\ell$ are elements of $U_\sigma$.
So the graded laws of the chart over $F$ form the image of a morphism from $\mathfrak G_\sigma$ to the variety of laws of rank $n$, in the sense of \cref{sec:src:4.1}, and the pairs whose law is smoothable form a closed subset of $\mathfrak G_\sigma$.
This closed subset contains $\mathfrak D_\sigma$.
Indeed, for a homomorphism $\theta'\colon P_\sigma\otimes F\to F$ the algebra $\mathcal A\otimes_{P_\sigma[t]}F[t]$ of Step 2 is a family of laws whose structure constants are polynomials in $t$.
Its member at $t=0$ is the graded law of the pair attached to $\theta'$, and its members at $t\ne0$ are isomorphic to $F^n$.
The values of $t$ at which the law is smoothable form a closed subset of the line that contains all $t\ne0$, hence also $t=0$.
Since $\mathfrak D_\sigma$ is dense in $\mathfrak G_\sigma$ by Step 5, every graded law of the chart over $F$ is smoothable.
\end{proof}

\subsubsection{Products of curves and their functions}\label{sec:app:PB1:curves}

The varieties $X$ of our separating configurations are products of factors of three kinds, which we call blocks.
A block has one, two or three coordinates and carries zero, one or two equations of degree two.
The more equations a product carries for a given number of coordinates, the larger is the value of $c$ that it reaches.
This paragraph describes the blocks and the functions of degree at most three on their products, and it verifies the conditions (a), (b) and (c) of \cref{app:PB1:config}.
The separation (d) is the subject of the paragraphs that follow.

Let $F$ be an algebraically closed field.
\begin{itemize}
\item A block of type $1$ has one coordinate $v$ and no equation.
It is the affine line, and $v$ is its parameter.
\item A block of type $2$ has two coordinates $(x,z)$ and the equation $xz=1$.
It is a hyperbola, parametrized by $s\in F^\times$ through $x=s$, $z=s^{-1}$.
\item A block of type $3$ has three coordinates $(x,z,w)$ and the two equations
\[
xz=1,\qquad wz=x^2+x .
\]
It is a curve, parametrized by $s\in F^\times$ through $x=s$, $z=s^{-1}$, $w=s^3+s^2$.
\end{itemize}
In the parametrization of the third block both terms of $w$ are needed: the derivative of $s^3$ vanishes in characteristic three, and that of $s^2$ in characteristic two.

To each block we attach a list of functions, which we call its local functions, each with a degree from $0$ to $3$:
\begin{equation}\label{eq:PB1:local}
\begin{array}{llllll}
\text{type }1:&\quad 1; &\quad v; &\quad v^2; &\quad v^3,\\[2pt]
\text{type }2:&\quad 1; &\quad x,\ z; &\quad x^2,\ z^2; &\quad x^3,\ z^3,\\[2pt]
\text{type }3:&\quad 1; &\quad x,\ z,\ w; &\quad x^2,\ z^2,\ xw,\ w^2; &\quad z^3,\ x^2w,\ xw^2,\ w^3 .
\end{array}
\end{equation}
In each row the functions are listed by increasing degree, the degree being that of the monomial, and the semicolons separate the degrees.
A block of type $2$ has six local functions of positive degree, and a block of type $3$ has eleven.

Consider a product of $r$ blocks of type $1$, of $b_2$ blocks of type $2$ and of $b_3$ blocks of type $3$.
It has
\[
e=r+2b_2+3b_3\ \text{ coordinates}\qquad\text{and}\qquad c=b_2+2b_3\ \text{ equations}.
\]
Let $X\subseteq F^e$ be the product of the blocks.
We take as free coordinates the coordinates $v$ of the blocks of type $1$ and the coordinates $x$ of the other blocks, and as dependent coordinates the coordinates $z$ and $w$.
There are $e-c=r+b_2+b_3$ free coordinates, one for each block, and the free coordinate of a block is its parameter.

\begin{lemma}\label{app:PB1:functions}
Let $X$ be a product of blocks as above, over an algebraically closed field $F$.
\begin{enumerate}[label=(\roman*)]
\item The set $X$ is the set of common zeros of the $c$ equations of the blocks, and it satisfies condition (b) of \cref{app:PB1:config}, with $T=F^r\times(F^\times)^{b_2+b_3}$.
\item The quadratic parts of the $c$ equations satisfy condition (a) of \cref{app:PB1:config}.
\item For $d\le3$ the products of local functions, one from each block, whose degrees add up to at most $d$ form a basis of $J_d(X)$.
In particular $\dim J_2(X)=n_2$ and $\dim J_3(X)=n_3$, so that condition (c) holds.
\end{enumerate}
\end{lemma}

\begin{proof}
(i) On a block of type $2$ the equation $xz=1$ holds if and only if $x\ne0$ and $z=x^{-1}$.
On a block of type $3$ the first equation gives $x\ne0$ and $z=x^{-1}$, and the second then gives $w=x(x^2+x)=x^3+x^2$.
So $X$ is the graph, over the set $T$ where the coordinates $x$ are nonzero, of the map whose components are the Laurent polynomials $x^{-1}$ and $x^3+x^2$.
For a block of type $2$ the derivative of $xz-1$ with respect to $z$ is $x$.
For a block of type $3$ the matrix of the derivatives of $xz-1$ and $wz-x^2-x$ with respect to $z$ and $w$ is
\[
\begin{pmatrix}x&0\\ w&z\end{pmatrix},
\]
with determinant $xz=1$ on the curve.
The matrix of condition (b) is formed of these blocks along the diagonal, so it is invertible at every point of $X$.

(ii) The quadratic parts are $xz$ for a block of type $2$, and $xz$ and $wz-x^2$ for a block of type $3$.
We grade the polynomial ring $F[x_1,\dots,x_e]$ by the blocks: the degree of a monomial is the vector of its degrees in the coordinates of the several blocks.
Each quadratic part is homogeneous for this grading, of degree two in its own block.
A product of a quadratic part of a block with a variable has degree at least two in that block and in no other.
So products that belong to different blocks have different degrees, and it suffices to consider one block at a time.
For a block of type $2$ the $e$ products of $xz$ with the variables are linearly independent, because the polynomial ring is a domain.
For a block of type $3$ the forms $xz$ and $wz-x^2$ have no common factor, since neither $x$ nor $z$ divides $wz-x^2$.
If $A\cdot xz+B\cdot(wz-x^2)=0$ with linear forms $A$ and $B$ in the $e$ variables, then $xz$ divides $B$, so $B=0$ and then $A=0$.
Hence the $2e$ products of these two forms with the variables are linearly independent.
The same argument with constants $A$ and $B$ shows that the quadratic parts themselves are linearly independent.

(iii) In each block the local functions are linearly independent as functions of the parameter.
For type $1$ they are distinct powers of $v$.
For types $2$ and $3$ they are Laurent polynomials in $s$ whose highest exponents are distinct: these exponents are
\[
0;\ 1,\,-1;\ 2,\,-2;\ 3,\,-3\qquad\text{and}\qquad 0;\ 1,\,-1,\,3;\ 2,\,-2,\,4,\,6;\ -3,\,5,\,7,\,9
\]
in the order of \eqref{eq:PB1:local}.
Products of linearly independent functions of separate variables are linearly independent.
So the products in the statement are linearly independent.

They span $J_d(X)$.
It suffices to see that on a block every monomial of degree $d'\le3$ in the coordinates is a combination of local functions of degree at most $d'$; a monomial of degree at most $d$ in all coordinates is a product of monomials of the blocks, and one replaces each factor.
For type $1$ there is nothing to show.
For type $2$ the monomial $x^iz^j$ equals $x^{i-j}$ or $z^{j-i}$ on the hyperbola.
For type $3$ the monomials of degree at most three that are not local functions are $xz$, $zw$, $x^3$, $x^2z$, $xz^2$, $xzw$, $z^2w$ and $zw^2$, and on the curve
\begin{gather*}
xz=1,\qquad zw=x^2+x,\qquad x^3=w-x^2,\qquad x^2z=x,\\
xz^2=z,\qquad xzw=w,\qquad z^2w=x+1,\qquad zw^2=x^2w+xw .
\end{gather*}
These identities are checked with the parametrization; the third one, for instance, reads $s^3=(s^3+s^2)-s^2$.

It remains to count.
The numbers of local functions of degrees $0,1,2,3$ are $(1,1,1,1)$, $(1,2,2,2)$ and $(1,3,4,4)$ for the three types.
These are the coefficients up to $q^3$ of the power series
\[
\frac1{1-q},\qquad\frac{1-q^2}{(1-q)^2},\qquad\frac{(1-q^2)^2}{(1-q)^3}.
\]
The number of products whose degrees add up to exactly $d$ is therefore, for $d\le3$, the coefficient of $q^d$ in $(1-q^2)^c(1-q)^{-e}$, and the number of products whose degrees add up to at most $d$ is the coefficient of $q^d$ in $(1-q^2)^c(1-q)^{-e-1}$.
For $d\le3$ this coefficient is $\binom{e+d}{d}-c\binom{e+d-2}{d-2}$.
For $d=2$ it is $\binom{e+2}{2}-c=n_2$, and for $d=3$ it is $\binom{e+3}{3}-c(e+1)=n_3$.
\end{proof}

The pairs $(e,c)$ that we need are reached as follows.
If $c\le e/2$ we take $c$ blocks of type $2$ and $r=e-2c$ blocks of type $1$.
If $e/2<c\le2e/3$ we take
\[
b_3=2c-e\quad\text{blocks of type }3\qquad\text{and}\qquad b_2=2e-3c\quad\text{blocks of type }2,
\]
and no block of type $1$; then $3b_3+2b_2=e$ and $2b_3+b_2=c$.
No product of blocks reaches a value of $c$ above $2e/3$, because each block has at most two equations for three coordinates.

For products without blocks of type $1$ we shall use a second basis of the function spaces, adapted to the blocks on which a function depends.
Let $X$ be a product of $b$ blocks of types $2$ and $3$, with parameters $s_1,\dots,s_b$.
For a local function $f$ of positive degree of the block $i$ we put
\[
\tilde f(s_i)=f(s_i)-f(1),
\]
and we call $\tilde f$ an anchored local function; it vanishes at $s_i=1$.
For a set $S$ of blocks, an anchored product with support $S$ is a product $\prod_{i\in S}\tilde f_i(s_i)$ of anchored local functions, one for each block of $S$.
Its degree is the sum of the degrees of the $f_i$.
The anchored product with empty support is the constant $1$.

\begin{lemma}\label{app:PB1:supports}
Let $X$ be a product of blocks of types $2$ and $3$, and let $d\le3$.
The anchored products of degree at most $d$ form a basis of $J_d(X)$.
Every $G\in J_3(X)$ has a unique decomposition
\[
G=\sum_SG_S,
\]
the sum being over the sets $S$ of at most three blocks, in which $G_S$ is a combination of anchored products with support $S$ and degree at most three.
The function $G_S$ depends only on the parameters $s_i$ with $i\in S$, and it vanishes when one of these parameters is set equal to $1$.
If $S$ has three elements, all the local functions that occur in $G_S$ have degree one.
\end{lemma}

\begin{proof}
A product of local functions of positive degree with support $S$ is the product of the functions $\tilde f_i+f_i(1)$.
Expanding it, we get the anchored product of the same functions plus a combination of anchored products of the same functions on proper subsets of $S$.
So the anchored products of degree at most $d$ are obtained from the basis of \cref{app:PB1:functions}(iii) by a triangular matrix with ones on the diagonal, when both families are ordered by the size of the support, and they form a basis.
The decomposition collects the terms with the same support.
A support has at most three elements because each factor has degree at least one, and when it has three elements each factor has degree one.
The last two properties of $G_S$ are clear from the definition of the anchored products.
\end{proof}

\subsubsection{Three grids on products of curves}\label{sec:app:PB1:threegrids}

In this paragraph $X$ is a product of $b=b_2+b_3\ge1$ blocks of types $2$ and $3$ over an algebraically closed field $F$, with parameters $s_1,\dots,s_b\in F^\times$.
So $e=2b_2+3b_3$ and $c=b_2+2b_3$, and this is the case $e/2\le c\le2e/3$.
We construct at most $n_2$ points of $X$ that separate $J_3(X)$ to first order.
The space $J_3(X)$ has dimension $n_3$, and a point gives $1+b$ conditions, its value and $b$ derivatives.
The points are few, and the proof that they suffice must use each of them.
We write $\nu_i\in\{2,3\}$ for the type of the block $i$, and $\partial_i$ for the derivative with respect to $s_i$.

A single block is treated directly.

\begin{lemma}\label{app:PB1:single}
Let $X$ be a single block of type $3$, respectively of type $2$.
Any seven, respectively four, distinct points of $X$ separate $J_3(X)$ to first order.
Here $n_2=8$, respectively $n_2=5$.
\end{lemma}

\begin{proof}
By \cref{app:PB1:functions} the space $J_3(X)$ is spanned by the local functions.
For type $3$ these are Laurent polynomials in $s$ with exponents between $-3$ and $9$, as one sees from $x=s$, $z=s^{-1}$ and $w=s^3+s^2$.
If $G\in J_3(X)$ vanishes with its derivative at seven distinct points of $F^\times$, then $s^3G$ is a polynomial of degree at most $12$ with seven double roots, so it is zero.
For type $2$ the exponents lie between $-3$ and $3$, and $s^3G$ is a polynomial of degree at most $6$ with four double roots.
The values of $n_2=1+e+D_e-c$ are $1+3+6-2$ and $1+2+3-1$.
\end{proof}

For $b\ge2$ the points lie on three grids.
A grid is given by scalars in $F^\times$: for each block $i$ a baseline $\rho_{i,0}$ and replacements $\rho_{i,l}$ with $1\le l\le\nu_i-1$.
So a block of type $2$ has one replacement and a block of type $3$ has two.
For two blocks $i\ne j$ we call a pair $(l,l')$ of indices of replacements admissible if it is not $(2,2)$.
There are three admissible pairs when both blocks have type $3$, two when exactly one has type $3$, and one when both have type $2$.
The nodes of the grid are the following points of $(F^\times)^b$, which we identify with points of $X$:
\begin{itemize}
\item the baseline node $N$, with $s_i=\rho_{i,0}$ for all $i$;
\item for each block $i$ and each replacement $l$, the node $N^{i,l}$ obtained from $N$ by changing $s_i$ to $\rho_{i,l}$;
\item for each pair of blocks $i<j$ and each admissible pair $(l,l')$, the node $N^{i,l;j,l'}$ obtained from $N$ by changing $s_i$ to $\rho_{i,l}$ and $s_j$ to $\rho_{j,l'}$.
\end{itemize}
A grid has
\[
1+c+\binom{b_2}{2}+2b_2b_3+3\binom{b_3}{2}
\]
nodes, since the number of replacements is $\sum_i(\nu_i-1)=c$.
We use three grids, with independent scalars $\rho_{g,i,l}$ and nodes $N_g$, $N_g^{i,l}$, $N_g^{i,l;j,l'}$ for $g=1,2,3$.
The three grids have different baselines; this is what makes the count work.

The proof that the nodes separate $J_3(X)$ reduces the question to linear systems that involve one, two or three blocks.
We describe these systems.
For a block $i$ let $\mathcal L_i$ be the list of its local functions of positive degree in \eqref{eq:PB1:local}, regarded as functions of the parameter, and let $\mathcal L^1_i$ be the sublist of those of degree one.
For a function $f$ of the parameter of the block $i$ we write $\partial f$ for its derivative and
\[
\Delta_{g,i,l}f=f(\rho_{g,i,l})-f(\rho_{g,i,0})\qquad(1\le l\le\nu_i-1).
\]
\begin{itemize}
\item The system of one block $i$ has the unknowns $c_f$, $f\in\mathcal L_i$, and for each $g$ the equations
\[
\sum_fc_f\,\partial f(\rho_{g,i,l})=0\quad(0\le l\le\nu_i-1),\qquad \sum_fc_f\,\Delta_{g,i,l}f=0\quad(1\le l\le\nu_i-1).
\]
\item The system of two blocks $i,j$ has the unknowns $c_{f,h}$, where $f\in\mathcal L_i$ and $h\in\mathcal L_j$ have degrees that add up to at most three.
For each $g$ and each admissible pair $(l,l')$ it has the three equations
\[
\sum c_{f,h}\,\Delta_{g,i,l}f\,\Delta_{g,j,l'}h=0,\qquad
\sum c_{f,h}\,\partial f(\rho_{g,i,l})\,\Delta_{g,j,l'}h=0,\qquad
\sum c_{f,h}\,\Delta_{g,i,l}f\,\partial h(\rho_{g,j,l'})=0,
\]
and for each $g$ and each replacement $l$ of $i$, respectively $l'$ of $j$, the equations
\[
\sum c_{f,h}\,\Delta_{g,i,l}f\,\partial h(\rho_{g,j,0})=0,\qquad\text{respectively}\qquad
\sum c_{f,h}\,\partial f(\rho_{g,i,0})\,\Delta_{g,j,l'}h=0 .
\]
\item The system of three blocks $i,j,k$ has the unknowns $c_{f,h,u}$ with $f\in\mathcal L^1_i$, $h\in\mathcal L^1_j$, $u\in\mathcal L^1_k$.
For each $g$ and each admissible pair $(l,l')$ for the blocks $i,j$ it has the equation
\[
\sum c_{f,h,u}\,\Delta_{g,i,l}f\,\Delta_{g,j,l'}h\,\partial u(\rho_{g,k,0})=0,
\]
and it has the equations obtained in the same way with the block $i$, respectively the block $j$, in the role of $k$.
\end{itemize}
Each system depends on the scalars $\rho_{g,i,l}$ of its blocks in the three grids, and up to the order of the blocks it is determined by their types.
The numbers of unknowns and equations are given in \cref{tab:PB1:local}.
For three blocks of type $3$, for instance, there are $3\cdot3\cdot3$ unknowns, and each grid gives three equations for each of the three choices of the block that is differentiated.

\begin{table}[ht]
\centering
\caption{The nine local systems. The last column is the greatest common divisor of the two integers $N$ in the proof of \cref{app:PB1:local}.}\label{tab:PB1:local}
\begin{tabular}{@{}lccl@{}}
\toprule
types of the blocks & unknowns & equations & greatest common divisor\\
\midrule
$3$ & $11$ & $15$ & $2^{60}\cdot3^{19}\cdot5^{12}$\\
$2$ & $6$ & $9$ & $2^{14}\cdot3^{7}\cdot5^{6}\cdot7^{5}$\\
$3,3$ & $33$ & $39$ & $2^{171}\cdot3^{75}\cdot5^{29}\cdot7^{13}\cdot11^{10}$\\
$3,2$ & $20$ & $27$ & $2^{62}\cdot3^{30}\cdot5^{12}\cdot7^{2}$\\
$2,2$ & $12$ & $15$ & $2^{28}\cdot3^{29}\cdot5^{10}\cdot11^{7}$\\
$3,3,3$ & $27$ & $27$ & $2^{92}\cdot3^{44}\cdot5^{19}\cdot7^{14}\cdot11^{6}$\\
$3,3,2$ & $18$ & $21$ & $2^{63}\cdot3^{25}\cdot5^{7}\cdot7^{10}$\\
$3,2,2$ & $12$ & $15$ & $2^{25}\cdot3^{11}\cdot5^{5}\cdot7^{6}\cdot11^{2}$\\
$2,2,2$ & $8$ & $9$ & $2^{23}\cdot3^{8}\cdot5^{4}\cdot7^{7}\cdot11\cdot17$\\
\bottomrule
\end{tabular}
\end{table}

\begin{lemma}\label{app:PB1:local}
For each of the nine lists of types in \cref{tab:PB1:local} and for every algebraically closed field $F$ there are scalars $\rho_{g,i,l}\in F^\times$ for which the system of these blocks has only the zero solution.
\end{lemma}

\begin{proof}
This is established by exact computation.
The entries of the matrix of a system are polynomials with integer coefficients in the scalars and their inverses.
For each of the nine systems the computation provides two assignments of integers between $1$ and $11$ to the scalars.
For each assignment it provides a set of rows of the matrix, as many as there are unknowns, such that the square matrix formed by these rows has a nonzero determinant over $\Q$.
Multiply each of these rows by the least common multiple of the denominators of its entries, let $D$ be the determinant of the resulting integer matrix, and let $N$ be the product of $\abs{D}$ and of the least common multiple of the scalars and of all the denominators.
If a prime $p$ does not divide $N$, then the scalars are nonzero modulo $p$, the matrix can be reduced modulo $p$, and the reduction of the square matrix is invertible.
So for these scalars the system has only the zero solution over $\F_p$.
Over $\Q$ this holds as well.
The greatest common divisor of the two integers $N$ is given, with its factorization, in the last column of \cref{tab:PB1:local}.
Only the primes $2$, $3$, $5$, $7$, $11$ and $17$ occur.
For each system and each prime $p$ in its row, the computation provides an assignment of nonzero scalars in a finite field of characteristic $p$ for which the matrix of the system has rank equal to the number of unknowns.
The finite fields are
\[
\F_2[t]/(t^5+t^2+1),\quad \F_3[t]/(t^3+2t+1),\quad \F_5[t]/(t^2+3),\quad \F_7[t]/(t^2+4),\quad \F_{11}[t]/(t^2+9),\quad \F_{17},
\]
of orders $32$, $27$, $25$, $49$, $121$ and $17$.
Thus for each system and each prime field, or a finite extension of it, there are scalars for which the system has only the zero solution.
The rank of a matrix does not change under an extension of the field, so the same scalars serve for every algebraically closed field of the same characteristic.
\end{proof}

\begin{remark}\label{app:PB1:certificate}
The data of this computation are in the file
\texttt{29\_round24\_two\_thirds\_sources/\allowbreak continuation\_round24\_grid\_certificates.json}
of the certificate archive.
For each of the nine systems it contains the two assignments of integers, the lists of selected rows, the determinants $D$, the integers $N$, their greatest common divisor with its factorization, and for each prime of the factorization the modulus of the finite field, the scalars and the rank.
The program \texttt{continuation\_round24\_grid\_certificates.py} in the same directory forms the matrices from the definitions above, recomputes the determinants over the integers and the ranks over the finite fields by exact elimination, and compares them with the file.
The determinants have up to $171$ decimal digits, and we do not print them.

The computation proves the existence of one assignment of scalars for each system in each characteristic, and nothing more.
The nine systems have fixed size, and they do not grow with the number of blocks.
The file \texttt{continuation\_round24\_full\_grid\_audit.json} contains in addition the ranks of the full matrices of values and first derivatives at the nodes of three grids for eight products of two to five blocks, with scalars chosen at random in the fields of orders $32$, $27$, $25$ and $101$.
All $32$ matrices have rank $n_3$, the largest being of rank $656$ for five blocks of type $3$.
These are checks of the formulas at sampled scalars.
They are not used in the proof of \cref{app:PB1:grids}.
\end{remark}

\begin{lemma}\label{app:PB1:grids}
Let $X$ be a product of $b\ge2$ blocks of types $2$ and $3$ over an algebraically closed field $F$.
There are scalars $\rho_{g,i,l}\in F^\times$ such that the nodes of the three grids separate $J_3(X)$ to first order.
The number of nodes is
\[
3\Bigl(1+c+\binom{b_2}{2}+2b_2b_3+3\binom{b_3}{2}\Bigr)=n_2-(b-2)-\binom{b_2}{2}\le n_2 .
\]
\end{lemma}

The idea of the proof is to peel off the components of a function according to their supports, in the sense of \cref{app:PB1:supports}, beginning with the largest supports.
A mixed difference over the four nodes $N$, $N^{i,l}$, $N^{j,l'}$, $N^{i,l;j,l'}$ of a grid removes every component that does not depend on both $s_i$ and $s_j$, and a derivative $\partial_k$ removes every component that does not depend on $s_k$.
Since no component depends on more than three parameters, such an operation isolates one component.
The conditions on its coefficients are then the equations of a local system.

\begin{proof}
We choose the scalars.
For every set of one, two or three blocks consider the local system of these blocks, formed with their scalars.
It has only the zero solution if and only if some maximal minor of its matrix is nonzero.
The minors are Laurent polynomials in the scalars, and by \cref{app:PB1:local} one of them is nonzero for suitable values of the scalars of the blocks concerned.
So the condition holds on a nonempty open subset of the torus of all scalars $\rho_{g,i,l}$.
This torus is irreducible, and there are finitely many conditions.
We fix scalars for which all the local systems have only the zero solution.

Let $G\in J_3(X)$ vanish at all nodes together with its derivatives $\partial_1G,\dots,\partial_bG$, and let $G=\sum_SG_S$ be the decomposition of \cref{app:PB1:supports}.

\smallskip\noindent
Step 1 (supports of three blocks).
Let $i,j,k$ be distinct blocks, let $g$ be a grid and $(l,l')$ an admissible pair for $i,j$.
The four nodes below belong to the grid, so
\[
\partial_kG\bigl(N_g^{i,l;j,l'}\bigr)-\partial_kG\bigl(N_g^{i,l}\bigr)-\partial_kG\bigl(N_g^{j,l'}\bigr)+\partial_kG(N_g)=0 .
\]
We evaluate the left side on each component $G_S$.
If $k\notin S$, then $\partial_kG_S=0$.
If $i\notin S$, then $G_S$ does not depend on $s_i$; the first and the third term cancel, and so do the second and the fourth.
If $j\notin S$, the first two terms cancel, and so do the last two.
So only $S=\{i,j,k\}$ contributes.
Write
\[
G_{\{i,j,k\}}=\sum c_{f,h,u}\,\tilde f(s_i)\,\tilde h(s_j)\,\tilde u(s_k),\qquad f\in\mathcal L^1_i,\ h\in\mathcal L^1_j,\ u\in\mathcal L^1_k .
\]
On this function the left side is $\sum c_{f,h,u}\,\Delta_{g,i,l}f\,\Delta_{g,j,l'}h\,\partial u(\rho_{g,k,0})$, because the constants $f(1)$ and $h(1)$ cancel in the differences and $\partial\tilde u=\partial u$.
The same computation applies with the roles of the three blocks exchanged.
Thus the coefficients $c_{f,h,u}$ satisfy the system of the three blocks, and they vanish.
Hence $G_S=0$ for every $S$ with three elements.

\smallskip\noindent
Step 2 (supports of two blocks).
Let $i<j$ be two blocks and write $G_{\{i,j\}}=\sum c_{f,h}\tilde f(s_i)\tilde h(s_j)$.
Let $g$ be a grid and $(l,l')$ an admissible pair.
We use five kinds of vanishing combinations.
Firstly,
\[
G\bigl(N_g^{i,l;j,l'}\bigr)-G\bigl(N_g^{i,l}\bigr)-G\bigl(N_g^{j,l'}\bigr)+G(N_g)=0 .
\]
A component $G_S$ contributes only if $S$ contains $i$ and $j$, as in Step 1, and then $S=\{i,j\}$ because the components with three blocks are zero.
This gives $\sum c_{f,h}\,\Delta_{g,i,l}f\,\Delta_{g,j,l'}h=0$.
Secondly,
\[
\partial_iG\bigl(N_g^{i,l;j,l'}\bigr)-\partial_iG\bigl(N_g^{i,l}\bigr)=0 .
\]
A component with $i\notin S$ has $\partial_iG_S=0$.
A component with $i\in S$ and $j\notin S$ takes the same value at the two nodes, which differ only in $s_j$.
So again only $S=\{i,j\}$ contributes, and we get $\sum c_{f,h}\,\partial f(\rho_{g,i,l})\,\Delta_{g,j,l'}h=0$.
Thirdly, the same with $i$ and $j$ exchanged gives $\sum c_{f,h}\,\Delta_{g,i,l}f\,\partial h(\rho_{g,j,l'})=0$.
Fourthly, for each replacement $l$ of the block $i$,
\[
\partial_jG\bigl(N_g^{i,l}\bigr)-\partial_jG(N_g)=0 ,
\]
which gives $\sum c_{f,h}\,\Delta_{g,i,l}f\,\partial h(\rho_{g,j,0})=0$ by the same reasoning.
Fifthly, for each replacement $l'$ of the block $j$, the difference $\partial_iG(N_g^{j,l'})-\partial_iG(N_g)$ gives $\sum c_{f,h}\,\partial f(\rho_{g,i,0})\,\Delta_{g,j,l'}h=0$.
These are the equations of the system of the two blocks.
So $G_S=0$ for every $S$ with two elements.

\smallskip\noindent
Step 3 (one block and the constant).
Now $G=G_\emptyset+\sum_iG_{\{i\}}$, where $G_{\{i\}}=\sum_fc_f\tilde f(s_i)$ with $f\in\mathcal L_i$.
The derivative $\partial_iG$ at the nodes $N_g$ and $N_g^{i,l}$ is $\sum_fc_f\,\partial f(\rho_{g,i,l})$ for $l=0$ and for the replacements $l$.
The difference $G(N_g^{i,l})-G(N_g)$ is $\sum_fc_f\,\Delta_{g,i,l}f$.
All these numbers are zero, so the $c_f$ satisfy the system of the block $i$ and vanish.
Finally $G=G_\emptyset$ is a constant, and it is zero because $G$ vanishes at a node.

\smallskip\noindent
It remains to count.
By \cref{app:PB1:functions}(iii), $n_2$ is the number of products of local functions of degree at most two:
\[
n_2=1+4b_2+7b_3+4\binom{b_2}{2}+6b_2b_3+9\binom{b_3}{2}.
\]
Three grids have $3+3b_2+6b_3+3\binom{b_2}{2}+6b_2b_3+9\binom{b_3}{2}$ nodes.
The difference is $b_2+b_3-2+\binom{b_2}{2}$.
\end{proof}

When $X$ is a product of two blocks of which at least one has type $3$, the number of nodes is $n_2$, with none to spare.

\subsubsection{Products of hyperbolas and free coordinates}\label{sec:app:PB1:hyperbolas}

For $c\le e/2$ the variety $X$ is a product of $c$ hyperbolas and of an affine space of dimension $r=e-2c$.
In this range the separation is proved without any computation.
There are two steps.
The first is a list of points on a product of hyperbolas alone, in \cref{app:PB1:torus}.
The second adds the free coordinates, in \cref{app:PB1:free}; the case $c=0$ is \cref{app:PB1:origin}.
A product of hyperbolas alone is also covered by \cref{app:PB1:grids}, but the proof given here does not depend on \cref{app:PB1:local}.

Let $F$ be an algebraically closed field and $c\ge1$.
The product of $c$ hyperbolas is identified with the torus $(F^\times)^c$, with coordinates $s_1,\dots,s_c$.
For an exponent vector $\alpha\in\Z^c$ put $\norm{\alpha}=\sum_i\abs{\alpha_i}$, and for $d\ge0$ let $\mathcal T(d)$ be the space of the Laurent polynomials spanned by the monomials $s^\alpha$ with $\norm\alpha\le d$.
By \cref{app:PB1:functions} the space of functions of degree at most $d$ on the product of hyperbolas is $\mathcal T(d)$ for $d\le3$, since the local functions of a hyperbola are the powers $s^u$ with $\abs u\le3$.
We have
\[
\dim\mathcal T(1)=1+2c,\qquad \dim\mathcal T(2)=1+4c+4\binom c2 ,
\]
and the second number is $n_2$ when $e=2c$.

\begin{lemma}\label{app:PB1:torus}
Let $c\ge1$.
There is a list of $\dim\mathcal T(2)$ points of $(F^\times)^c$ with the following two properties.
\begin{enumerate}[label=(\roman*)]
\item A function in $\mathcal T(2)$ that vanishes at the points of the list is zero.
\item A function in $\mathcal T(3)$ that vanishes at the points of the list together with its first derivatives is zero.
\end{enumerate}
\end{lemma}

The proof constructs a list with property (ii) in two stages, and then moves it to a general position where (i) holds as well.
The first stage consists of points near the point $(1,\dots,1)$ in which at most two coordinates differ from $1$.
It removes all components of a function that depend on at most two coordinates, and it leaves two unknown coefficients for each set of three coordinates.
The second stage is one grid with another baseline, whose replacements are different in each coordinate.
It removes the two remaining coefficients.

\begin{proof}
We use the functions
\[
\gamma(s)=s+s^{-1}-2=\frac{(s-1)^2}{s},\qquad \vartheta(s)=s-1
\]
of one variable.
They form a basis of the span of the anchored local functions $s-1$ and $s^{-1}-1$ of degree one, and
\[
\gamma(1)=\vartheta(1)=0,\qquad \partial\gamma(1)=0,\qquad \partial\vartheta(1)=1 .
\]

\smallskip\noindent
Stage 1.
Choose four distinct scalars $\lambda_1,\lambda_2,\lambda_3,\lambda_4\in F^\times$, different from $1$, with $\lambda_1^2\ne\lambda_2^2$.
The first list consists of the point $(1,\dots,1)$, of the $4c$ points in which one coordinate $s_i$ equals some $\lambda_m$ and the others equal $1$, and of the $2\binom c2$ points in which two coordinates $s_i,s_j$ equal the same $\lambda_m$ with $m\in\{1,2\}$ and the others equal $1$.
Let $G\in\mathcal T(3)$ vanish at these points together with its first derivatives, and let $G=\sum_SG_S$ be the decomposition of \cref{app:PB1:supports}.
In a point of the list every anchored function of a coordinate that equals $1$ vanishes.

Let $i$ be a coordinate.
The restriction of $G$ to the line on which the other coordinates equal $1$ is $G_\emptyset+G_{\{i\}}(s_i)$, a Laurent polynomial in $s_i$ with exponents between $-3$ and $3$.
It vanishes with its derivative at the five points $1,\lambda_1,\dots,\lambda_4$.
Multiplied by $s_i^3$ it is a polynomial of degree at most $6$ with five double roots, so it is zero.
Its value at $s_i=1$ is $G_\emptyset$.
Hence $G_\emptyset=0$ and $G_{\{i\}}=0$ for all $i$.

Let $i\ne j$.
At the five points of the list on the line of the coordinate $i$, the derivative $\partial_jG$ equals $\partial_jG_{\{i,j\}}(s_i,1)$: every other component that depends on $s_j$ contains an anchored factor in a third coordinate, which equals $1$.
The function $s_i\mapsto\partial_jG_{\{i,j\}}(s_i,1)$ is a Laurent polynomial with exponents between $-2$ and $2$, because each anchored product in $G_{\{i,j\}}$ has degree at least one in the coordinate $j$.
It has five distinct zeros, so it vanishes identically.
In the same way $\partial_iG_{\{i,j\}}(1,s_j)$ vanishes identically.
Moreover $G_{\{i,j\}}(1,s_j)=0$ and $G_{\{i,j\}}(s_i,1)=0$ identically.
So $G_{\{i,j\}}$, as a Laurent polynomial in $s_i$ over the ring of Laurent polynomials in $s_j$, vanishes at $s_i=1$ together with its derivative, and it is divisible by $(s_i-1)^2$.
It is likewise divisible by $(s_j-1)^2$, and the two factors are coprime.
Therefore
\[
G_{\{i,j\}}=\gamma(s_i)\,\gamma(s_j)\,H
\]
with a Laurent polynomial $H$ in $s_i$ and $s_j$.
We bound the exponents of $H$.
For a pair of signs $\epsilon=(\epsilon_i,\epsilon_j)$ and a nonzero Laurent polynomial $E$ let $w_\epsilon(E)$ be the largest value of $\epsilon_i\alpha_i+\epsilon_j\alpha_j$ over the exponents $(\alpha_i,\alpha_j)$ of $E$.
Then $w_\epsilon(EE')=w_\epsilon(E)+w_\epsilon(E')$, because the terms on which the largest value is attained are multiplied in a domain.
Now $w_\epsilon(\gamma(s_i)\gamma(s_j))=2$ and $w_\epsilon(G_{\{i,j\}})\le3$ for the four pairs of signs.
So $w_\epsilon(H)\le1$ for all of them, which means that $\abs{\alpha_i}+\abs{\alpha_j}\le1$ for every exponent of $H$:
\[
H=u_0+u_1s_i+u_2s_i^{-1}+u_3s_j+u_4s_j^{-1}.
\]
At the two points of the list with $s_i=s_j=\lambda_m$, $m\in\{1,2\}$, the values of $G$, $\partial_iG$ and $\partial_jG$ are those of $G_{\{i,j\}}$, and $\gamma(\lambda_m)\ne0$.
So $H$ vanishes at $(\lambda_m,\lambda_m)$, and then the vanishing of $\partial_iG_{\{i,j\}}$ and $\partial_jG_{\{i,j\}}$ gives $\partial_iH=\partial_jH=0$ there.
Since $\partial_iH=u_1-u_2s_i^{-2}$ vanishes at $\lambda_1$ and at $\lambda_2$, and $\lambda_1^2\ne\lambda_2^2$, we get $u_2=0$ and $u_1=0$.
Likewise $u_3=u_4=0$, and then $u_0=H(\lambda_1,\lambda_1)=0$.
Hence $G_S=0$ for every $S$ with two elements.

There remain the components $G_S$ with three elements $S=\{i,j,k\}$.
Such a component is a combination of products of anchored functions of degree one, so
\[
G_S=\sum_{A\subseteq S}c_A\prod_{v\in A}\vartheta(s_v)\prod_{v\in S\setminus A}\gamma(s_v)
\]
with eight coefficients $c_A$, which depend on $S$.
Consider $\partial_kG$ at the two points with $s_i=s_j=\lambda_m$, $m\in\{1,2\}$.
Only $G_S$ contributes, since any other set of three coordinates that contains $k$ contains a coordinate outside $S$.
At $s_k=1$ the derivative of $\gamma$ is $0$ and that of $\vartheta$ is $1$, so only the sets $A$ that contain $k$ contribute.
Dividing by $\gamma(\lambda_m)^2$ and putting
\[
\zeta_m=\frac{\vartheta(\lambda_m)}{\gamma(\lambda_m)}=\frac{\lambda_m}{\lambda_m-1}\qquad(m=1,2),
\]
we obtain
\[
c_{\{k\}}+\bigl(c_{\{i,k\}}+c_{\{j,k\}}\bigr)\zeta_m+c_{\{i,j,k\}}\,\zeta_m^2=0\qquad(m=1,2).
\]
Here $\zeta_1\ne\zeta_2$, because $\lambda_1\ne\lambda_2$.
The two equations are therefore equivalent to
\[
c_{\{k\}}=\zeta_1\zeta_2\,c_{\{i,j,k\}},\qquad c_{\{i,k\}}+c_{\{j,k\}}=-(\zeta_1+\zeta_2)\,c_{\{i,j,k\}} .
\]
The same holds with $i$ or $j$ in the role of $k$.
So the three coefficients $c_{\{i\}},c_{\{j\}},c_{\{k\}}$ are equal to $\zeta_1\zeta_2c_{\{i,j,k\}}$, and the three sums of two of the coefficients $c_{\{i,j\}},c_{\{i,k\}},c_{\{j,k\}}$ are equal to $-(\zeta_1+\zeta_2)c_{\{i,j,k\}}$.
The coefficient $c_\emptyset$ is not restricted.

If the characteristic is not two, the three coefficients $c_{\{i,j\}},c_{\{i,k\}},c_{\{j,k\}}$ are equal to $-\bar\zeta\,c_{\{i,j,k\}}$, where $\bar\zeta=(\zeta_1+\zeta_2)/2$.
Writing $\gamma_v=\gamma(s_v)$ and $\vartheta_v=\vartheta(s_v)$, we get
\begin{equation}\label{eq:PB1:residual}
G_S=A_S\,\Gamma_S+B_S\,H_S,\qquad \Gamma_S=\gamma_i\gamma_j\gamma_k ,
\end{equation}
with scalars $A_S=c_\emptyset$ and $B_S=c_{\{i,j,k\}}$ and with
\[
H_S=\vartheta_i\vartheta_j\vartheta_k-\bar\zeta\,(\vartheta_i\vartheta_j\gamma_k+\vartheta_i\gamma_j\vartheta_k+\gamma_i\vartheta_j\vartheta_k)+\zeta_1\zeta_2\,(\vartheta_i\gamma_j\gamma_k+\gamma_i\vartheta_j\gamma_k+\gamma_i\gamma_j\vartheta_k).
\]
If the characteristic is two, adding the three equations for the sums of two coefficients gives $0=(\zeta_1+\zeta_2)c_{\{i,j,k\}}$, and $\zeta_1+\zeta_2\ne0$.
So $c_{\{i,j,k\}}=0$, the coefficients $c_{\{i\}},c_{\{j\}},c_{\{k\}}$ vanish, and $c_{\{i,j\}}=c_{\{i,k\}}=c_{\{j,k\}}$.
Then \eqref{eq:PB1:residual} holds with $B_S$ this common value and
\[
H_S=\vartheta_i\vartheta_j\gamma_k+\vartheta_i\gamma_j\vartheta_k+\gamma_i\vartheta_j\vartheta_k .
\]
In every characteristic the functions that satisfy the conditions of the first list are thus the sums $\sum_S(A_S\Gamma_S+B_SH_S)$ over the sets $S$ of three coordinates.
For $c\le2$ there are no such sets, and the first list has property (ii).

\smallskip\noindent
Stage 2.
Let $c\ge3$.
Choose $\varrho\in F^\times$ with $\varrho^2\ne1$, so that $\partial\gamma(\varrho)=1-\varrho^{-2}\ne0$, and put
\[
Y=\frac{\partial\vartheta(\varrho)}{\partial\gamma(\varrho)}=\frac{\varrho^2}{\varrho^2-1}.
\]
If the characteristic is not two we choose $\varrho$ such that also $Y\ne\bar\zeta$; this excludes finitely many values of $\varrho$.
For each coordinate $i$ choose $\varrho_i\in F^\times$ with $\varrho_i\ne\varrho$ and $\varrho\varrho_i\ne1$.
Then $\gamma(\varrho_i)-\gamma(\varrho)=(\varrho_i-\varrho)(1-(\varrho\varrho_i)^{-1})\ne0$, and we put
\[
\chi_i=\frac{\vartheta(\varrho_i)-\vartheta(\varrho)}{\gamma(\varrho_i)-\gamma(\varrho)}=\frac{\varrho\varrho_i}{\varrho\varrho_i-1}.
\]
Different values of $\varrho_i$ give different values of $\chi_i$.
We choose the $\varrho_i$ such that $\chi_1,\dots,\chi_c$ are distinct and such that, for every $i$,
\[
\chi_i\,(Y-\bar\zeta)-\bar\zeta\,Y+\zeta_1\zeta_2\ne0\quad\text{if the characteristic is not two},\qquad
\chi_i+Y\ne0\quad\text{if it is two}.
\]
Each condition excludes finitely many values of $\varrho_i$.

The second list consists of the point $(\varrho,\dots,\varrho)$, of the $c$ points obtained from it by replacing one coordinate $s_i$ by $\varrho_i$, and of the points obtained by replacing two coordinates $s_i,s_j$ by $\varrho_i,\varrho_j$, for all pairs $\{i,j\}$ except the $\lfloor c/2\rfloor$ pairs $\{1,2\},\{3,4\},\dots$.
We call the pairs that are used retained.
Three coordinates contain at most one of the excluded pairs, so at least two of their three pairs are retained, and two retained pairs among three coordinates have a coordinate in common.

Let $G=\sum_S(A_S\Gamma_S+B_SH_S)$ vanish with its first derivatives at the points of the second list.
Let $S=\{i,j,k\}$ and suppose that $\{i,j\}$ is retained.
Take the mixed difference of $\partial_kG$ over the four points in which none, one or both of the coordinates $s_i,s_j$ are replaced.
As in the proof of \cref{app:PB1:grids}, the components that do not depend on all of $s_i,s_j,s_k$ drop out, and only $G_S$ contributes.
On a product of functions of $s_i$, $s_j$, $s_k$ the mixed difference replaces the first two factors by their differences between $\varrho_i$ and $\varrho$, respectively $\varrho_j$ and $\varrho$, and the third by its derivative at $\varrho$.
Dividing by the nonzero number $(\gamma(\varrho_i)-\gamma(\varrho))(\gamma(\varrho_j)-\gamma(\varrho))\,\partial\gamma(\varrho)$ therefore replaces $\gamma_i,\gamma_j,\gamma_k$ by $1$ and $\vartheta_i,\vartheta_j,\vartheta_k$ by $\chi_i,\chi_j,Y$.
We obtain
\[
A_S+R_k\,B_S=0,
\]
where, if the characteristic is not two,
\[
R_k=\chi_i\chi_jY-\bar\zeta\,(\chi_i\chi_j+\chi_iY+\chi_jY)+\zeta_1\zeta_2\,(\chi_i+\chi_j+Y),
\]
and, if the characteristic is two, $R_k=\chi_i\chi_j+\chi_iY+\chi_jY$.
Two of the pairs in $S$ are retained; let them be $\{i,j\}$ and $\{i,k\}$.
The second gives $A_S+R_jB_S=0$, where $R_j$ is obtained from $R_k$ by exchanging $\chi_j$ and $\chi_k$.
A direct computation gives
\[
R_k-R_j=
\begin{cases}
(\chi_j-\chi_k)\bigl(\chi_i\,(Y-\bar\zeta)-\bar\zeta\,Y+\zeta_1\zeta_2\bigr),&\text{characteristic not two},\\
(\chi_j-\chi_k)(\chi_i+Y),&\text{characteristic two}.
\end{cases}
\]
This is not zero by the choice of the $\varrho_i$.
Hence $B_S=0$ and $A_S=0$, for every $S$, and $G=0$.
The two lists together have property (ii).

\smallskip\noindent
Count and general position.
For $c\le2$ the first list has $1+4c+2\binom c2\le\dim\mathcal T(2)$ points.
For $c\ge3$ the two lists have $2+5c+3\binom c2-\lfloor c/2\rfloor$ points, and
\[
\dim\mathcal T(2)-\Bigl(2+5c+3\binom c2-\lfloor c/2\rfloor\Bigr)=\binom c2-c-1+\lfloor c/2\rfloor ,
\]
which is $0$ for $c=3$ and positive for $c\ge4$.
We complete the list to $N=\dim\mathcal T(2)$ points by repeating a point.
Property (ii) is the condition that a matrix of values and derivatives has rank $\dim\mathcal T(3)$, so the lists of $N$ points with property (ii) form an open subset of the torus $(F^\times)^{cN}$, and we have shown that it is not empty.
The lists with property (i) are those for which the square matrix of the values of the monomials of $\mathcal T(2)$ is invertible.
They form an open subset as well, and it is not empty because these monomials are linearly independent functions on the torus, as in Step 3 of the proof of \cref{app:PB1:descent}.
The torus is irreducible, so there is a list with both properties.
\end{proof}

We add free coordinates.
Let $r\ge0$ and let $X=(F^\times)^c\times F^r$ be the product of $c\ge1$ hyperbolas and of $r$ blocks of type $1$, with coordinates $(s,v)$.
By \cref{app:PB1:functions} the space $J_d(X)$ is spanned, for $d\le3$, by the functions $s^\alpha v^\beta$ with $\norm\alpha+\abs\beta\le d$.
Let $\epsilon_1,\dots,\epsilon_r$ be the coordinate vectors of $F^r$.

\begin{lemma}\label{app:PB1:free}
Let $c\ge1$, $r\ge0$ and $e=2c+r$.
Let $\mathfrak a$ be a list of points of the torus as in \cref{app:PB1:torus}, let $\mathfrak b$ be a list of $1+2c$ points of the torus such that a function in $\mathcal T(1)$ that vanishes on $\mathfrak b$ is zero, and for $i<j$ let $\tau_{ij}$ be any point of the torus.
The points
\[
(\tau,0)\ \ (\tau\in\mathfrak a),\qquad (\tau,\epsilon_i)\ \ (\tau\in\mathfrak b,\ 1\le i\le r),\qquad (\tau_{ij},\epsilon_i+\epsilon_j)\ \ (1\le i<j\le r)
\]
of $X$ separate $J_3(X)$ to first order.
Their number is $n_2-r$.
\end{lemma}

A list $\mathfrak b$ exists because the $1+2c$ monomials of $\mathcal T(1)$ are linearly independent functions.

\begin{proof}
Let $G\in J_3(X)$ vanish at these points together with its first derivatives.
Write $G=\sum_\beta G_\beta(s)\,v^\beta$ with $G_\beta\in\mathcal T(3-\abs\beta)$.
At the points $(\tau,0)$ the function $G$ and its derivatives in the coordinates $s$ are those of $G_0\in\mathcal T(3)$.
So $G_0=0$ by property (ii) of the list $\mathfrak a$.
The derivative of $G$ in $v_i$ at $(\tau,0)$ is the value at $\tau$ of the coefficient of $v_i$, which lies in $\mathcal T(2)$.
This coefficient is zero by property (i) of $\mathfrak a$.
There remains
\[
G=\sum_{i\le j}A_{ij}(s)\,v_iv_j+\sum_{i\le j\le k}B_{ijk}\,v_iv_jv_k ,
\]
with $A_{ij}\in\mathcal T(1)$ and constants $B_{ijk}$, the index of $B$ being the multiset of the three variables.

At a point $(\tau,\epsilon_i)$ with $\tau\in\mathfrak b$ the value of $G$ is $A_{ii}(\tau)+B_{iii}$ and its derivative in $v_i$ is $2A_{ii}(\tau)+3B_{iii}$.
Subtracting twice the first number from the second gives $B_{iii}=0$, in every characteristic.
Then $A_{ii}$ vanishes on $\mathfrak b$, so $A_{ii}=0$.
For $j\ne i$ the derivative of $G$ in $v_j$ at $(\tau,\epsilon_i)$ is $A_{ij}(\tau)+B_{iij}$.
So the function $A_{ij}+B_{iij}$ of $\mathcal T(1)$ vanishes on $\mathfrak b$; it is zero, which means that $A_{ij}$ is the constant $-B_{iij}$.
Exchanging $i$ and $j$ we get $A_{ij}=-B_{ijj}$ as well.
The value of $G$ at $(\tau_{ij},\epsilon_i+\epsilon_j)$ is then
\[
A_{ij}+B_{iij}+B_{ijj}=-A_{ij},
\]
so $A_{ij}=B_{iij}=B_{ijj}=0$.
Finally, for a third index $k$ the derivative of $G$ in $v_k$ at $(\tau_{ij},\epsilon_i+\epsilon_j)$ is $B_{ijk}$, which is therefore zero.
Thus $G=0$.

The number of the functions $s^\alpha v^\beta$ with $\norm\alpha+\abs\beta\le2$ is $n_2=\dim\mathcal T(2)+r\dim\mathcal T(1)+\binom{r+1}{2}$, and the number of points is $\dim\mathcal T(2)+r(1+2c)+\binom r2$.
The difference is $r$.
\end{proof}

When there are no equations, the points can be written down.

\begin{lemma}\label{app:PB1:origin}
Let $c=0$, so that $X=F^e$ and $n_2=1+2e+\binom e2$.
Let $a\in F$ be different from $0$ and $1$.
The $n_2$ points
\[
0,\qquad \epsilon_i,\quad a\,\epsilon_i\quad(1\le i\le e),\qquad \epsilon_i+\epsilon_j\quad(1\le i<j\le e)
\]
separate the polynomials of degree at most three to first order.
\end{lemma}

\begin{proof}
Let $G$ be a polynomial of degree at most three in $x_1,\dots,x_e$ that vanishes at these points together with its first derivatives.
At the origin this removes the constant and the linear terms, so that
\[
G=\sum_{i\le j}A_{ij}\,x_ix_j+\sum_{i\le j\le k}B_{ijk}\,x_ix_jx_k .
\]
The values at $\epsilon_i$ and $a\epsilon_i$ are $A_{ii}+B_{iii}$ and $a^2(A_{ii}+aB_{iii})$.
Both vanish and $a\ne0,1$, hence $A_{ii}=B_{iii}=0$.
For $j\ne i$ the derivatives in $x_j$ at $\epsilon_i$ and $a\epsilon_i$ are $A_{ij}+B_{iij}$ and $a(A_{ij}+aB_{iij})$, hence $A_{ij}=B_{iij}=0$.
This holds for all ordered pairs, so only the coefficients $B_{ijk}$ with three distinct indices remain, and $B_{ijk}$ is the derivative of $G$ in $x_k$ at $\epsilon_i+\epsilon_j$.
\end{proof}

\subsubsection{The rate of graded laws on the band}\label{sec:app:PB1:chartrate}

We combine the constructions.

\begin{proposition}\label{app:PB1:exist}
Let $e\ge1$ and $0\le c\le\lfloor2e/3\rfloor$.
There is a set $I$ of free indices such that a separating configuration for $(e,c)$ exists over every algebraically closed field.
\end{proposition}

\begin{proof}
We take for $X$ the product of blocks described after \cref{app:PB1:functions}, with the coordinates of affine space numbered block by block, and with the free and dependent coordinates of that lemma.
This choice does not depend on the field.
By \cref{app:PB1:functions} the equations of the blocks satisfy the conditions (a), (b) and (c) of \cref{app:PB1:config}, and $c\le e-1$.
It remains to find at most $n_2$ points of $X$ that separate $J_3(X)$ to first order.

If $c=0$, these are the points of \cref{app:PB1:origin}.
If $1\le c\le e/2$, then $X$ is a product of $c$ hyperbolas and of $r=e-2c$ blocks of type $1$, and \cref{app:PB1:free} applies; for $r=0$ its points are those of \cref{app:PB1:torus}.
If $e/2<c\le2e/3$, then $X$ is a product of $b_3=2c-e\ge1$ blocks of type $3$ and of $b_2=2e-3c\ge0$ blocks of type $2$.
When $b_2+b_3=1$ this is a single block of type $3$, and \cref{app:PB1:single} applies.
When $b_2+b_3\ge2$, \cref{app:PB1:grids} applies.
\end{proof}

\begin{theorem}\label{app:PB1:chartrate}
Let $e\ge1$ and $0\le c\le\lfloor2e/3\rfloor$, and let $\sigma$ be a chart.
\begin{enumerate}[label=(\roman*)]
\item The universal graded law $G_\sigma$ has multiplication rate at most $n=e+D_e-c+2$ over $U_\sigma$, and every graded law of the chart $\sigma$ over a nonzero commutative ring has optimal multiplication rate.
\item Over an algebraically closed field every graded law of the chart $\sigma$ is smoothable.
\end{enumerate}
\end{theorem}

\begin{proof}
This is \cref{app:PB1:descent}, whose hypothesis holds by \cref{app:PB1:exist}.
\end{proof}

The exact computation of \cref{app:PB1:local} enters this theorem only for $e/2<c\le2e/3$ and $e-c\ge2$.
For $c\le e/2$, and for $(e,c)=(3,2)$, the proof uses no computation.

\subsubsection{Normalized laws}\label{sec:app:PB1:normalized}

We now prove \cref{app:PB1:band}.
A normalized law need not be graded.
Its quadratic product need not be onto, and its top corrections are arbitrary.
We show that the universal normalized law becomes graded after a localization of its coefficient ring that is pure as an extension of abelian groups.
After the localization the quadratic product is onto and its kernel has a basis in one fixed chart.
The chart is chosen so that a single generator, $x_1$, occurs in all the quadratic pivots, which makes it available for every $c\le e-1$.
The top corrections of the relations are then removed by moving the other generator of each pivot by a multiple of the vector $u_1$, which pairs with $x_1$ and with no other generator.

Fix $e\ge1$, $0\le c\le e-1$, $h=D_e-c$, and an active rank $k$ with $1\le k\le\min(e,h)$.
As explained after \cref{src:15.2:def1}, a normalized law of active rank $k$ over a ring $A$, written in the bases $x_1,\dots,x_e$ of $V$, $u_1,\dots,u_h$ of $W$ and $\ell$ of $L$ of that definition, has the products
\[
x_ax_b=\sum_{j=1}^h\beta^j_{ab}\,u_j+\tau_{ab}\,\ell,\qquad x_iu_j=\delta_{ij}\,\ell\ \ (i,j\le k),
\]
all other products of two elements of the bases, apart from the unit, being zero.
The coefficients $\beta^j_{ab}=\beta^j_{ba}$ and $\tau_{ab}=\tau_{ba}$ are subject only to the following conditions: for $a,b,j\le k$ the coefficient $\beta^j_{ab}$ is symmetric in the three indices, and $\beta^j_{ab}=0$ when $j\le k$ and one of $a,b$ is larger than $k$.

Let $N$ be the polynomial ring over $\Z$ in the following indeterminates: one indeterminate $\phi_{abj}$ for each multiset $\{a,b,j\}$ of three indices in $\{1,\dots,k\}$; the coefficients $\beta^j_{ab}$ with $j>k$ and $a\le b$; and the coefficients $\tau_{ab}$ with $a\le b$.
For $a,b,j\le k$ we put $\beta^j_{ab}=\phi_{abj}$, and we put $\beta^j_{ab}=0$ when $j\le k<\max(a,b)$.
With these coefficients the products above define the universal normalized law $\mathcal N$ over $N$, which is a structural law by the remark after \cref{src:15.2:def1}.
Every normalized law of active rank $k$ over a ring $A$ is the base change of $\mathcal N$ along the homomorphism $N\to A$ given by its coefficients.

For a monomial $m=x_ax_b$ we write $\beta^j_m=\beta^j_{ab}$ and $\tau_m=\tau_{ab}$.
The quadratic product of $\mathcal N$ sends $m$ to $\sum_j\beta^j_mu_j$.
Its cubic map $\Phi$ has the values $\Phi(x_ax_bx_j)=\phi_{abj}$ when $a,b,j\le k$, and $\Phi(x_ax_bx_j)=0$ when one of the indices exceeds $k$.
For a quadratic form $f=\sum_{a\le b}f_{ab}\,x_ax_b$ with coefficients in an $N$-algebra $B$ we write $f(x)=\sum_{a\le b}f_{ab}\,x_ax_b$ for the corresponding element of $\mathcal N\otimes_NB$, the products being taken in the algebra.
Its component in $W$ is $\beta(f)$, and its component in $B\ell$ is $\sum_{a\le b}f_{ab}\tau_{ab}\,\ell$.

The chart that we use has the pivots $x_1x_2,\dots,x_1x_{c+1}$.
It is convenient to write
\[
y_a=x_{a+1}\quad(1\le a\le c),\qquad v_j=x_{c+1+j}\quad(1\le j\le e-1-c),
\]
so that the variables are $x_1$, the $y_a$ and the $v_j$.
Let $\mathcal P_\times$ consist of the pivots $p_a=x_1y_a$ for $1\le a\le c$, and let $\mathcal C_\times$ consist of the following $ce$ monomials:
\begin{gather*}
x_1^2y_a,\qquad x_1y_av_j,\qquad x_1y_a^2\qquad(1\le a\le c,\ 1\le j\le e-1-c),\\
x_1y_ay_b,\qquad y_a^2y_b\qquad(1\le a<b\le c).
\end{gather*}
These monomials are distinct, and their number is $c+c(e-1-c)+c+2\binom c2=ce$.
We call $\sigma_\times=(\mathcal P_\times,\mathcal C_\times)$ the chart with shared cross pivots.
When $c=0$ it is empty.

\begin{lemma}\label{app:PB1:cross}
Let $q^\circ$ be the family with $q^\circ_{a,y_ay_b}=1$ for $b\ne a$ and $q^\circ_{a,m}=0$ for all other $m$, so that
\[
Q^\circ_a=x_1y_a+\sum_{b\ne a}y_ay_b=y_a\Bigl(x_1+\sum_{b\ne a}y_b\Bigr)\qquad(1\le a\le c).
\]
Then $\Delta_{\sigma_\times}(q^\circ)=\pm1$.
In particular the $ce$ forms $x_iQ^\circ_a$ are linearly independent over every field.
\end{lemma}

\begin{proof}
The matrix in question has a row for each of the $ce$ forms $x_iQ^\circ_a$ and a column for each monomial of $\mathcal C_\times$.
For $a<b$ we replace the two rows of $y_bQ^\circ_a$ and $y_aQ^\circ_b$ by the rows of $y_bQ^\circ_a$ and of $y_bQ^\circ_a-y_aQ^\circ_b$.
This changes the determinant only by a sign.
The forms are
\begin{align*}
x_1Q^\circ_a&=x_1^2y_a+\sum_{b\ne a}x_1y_ay_b, &
v_jQ^\circ_a&=x_1y_av_j+\sum_{b\ne a}y_ay_bv_j,\\
y_aQ^\circ_a&=x_1y_a^2+\sum_{b\ne a}y_a^2y_b, &
y_bQ^\circ_a&=x_1y_ay_b+y_ay_b^2+\sum_{d\ne a,b}y_ay_by_d,
\end{align*}
and for $a<b$
\[
y_bQ^\circ_a-y_aQ^\circ_b=y_ay_b^2-y_a^2y_b .
\]
We pair the rows with the columns as follows: $x_1Q^\circ_a$ with $x_1^2y_a$, $v_jQ^\circ_a$ with $x_1y_av_j$, $y_aQ^\circ_a$ with $x_1y_a^2$, and for $a<b$ the form $y_bQ^\circ_a$ with $x_1y_ay_b$ and the difference with $y_a^2y_b$.
Order both the rows and the columns in five groups, in the order in which they were just listed.
We read off the coefficients of each form on the monomials of $\mathcal C_\times$.
The form $x_1Q^\circ_a$ has the coefficient $1$ on its own monomial of the first group, coefficients on monomials $x_1y_ay_b$ of the fourth group, and no others.
The form $v_jQ^\circ_a$ has only its own monomial; the monomials $y_ay_bv_j$ do not belong to $\mathcal C_\times$.
The form $y_aQ^\circ_a$ has its own monomial and monomials $y_a^2y_b$ of the fifth group.
The form $y_bQ^\circ_a$ with $a<b$ has only its own monomial, because $y_ay_b^2$ with $a<b$ and the monomials $y_ay_by_d$ do not belong to $\mathcal C_\times$.
The difference has the coefficient $-1$ on its own monomial and no other.
So the matrix is block triangular, with diagonal blocks equal to the identity or to minus the identity, and its determinant is $\pm1$.
This computation takes place over $\Z$, so it is valid in every characteristic.
\end{proof}

\begin{proposition}\label{app:PB1:normalized}
Let $\delta_1\in N$ be the determinant of the square matrix $(\beta^j_m)$ of size $h$, with $1\le j\le h$ and $m\in M_2\setminus\mathcal P_\times$.
There is an element $\delta_2\in N$ with the following properties, where $N'=N[(\delta_1\delta_2)^{-1}]$.
\begin{enumerate}[label=(\roman*)]
\item The inclusion $N\subseteq N'$ is pure as an inclusion of abelian groups.
\item There is a homomorphism $U_{\sigma_\times}\to N'$ along which the universal graded law $G_{\sigma_\times}$ of the chart $\sigma_\times$ becomes isomorphic to $\mathcal N\otimes_NN'$.
\end{enumerate}
\end{proposition}

The isomorphism in (ii) is a change of basis.
In the new basis the generators $x_{a+1}$ are moved by multiples of $u_1$, and the vectors of $W$ are replaced by the products of the generators at the monomials that are not pivots.

\begin{proof}
Step 1 (the relations).
Over $N_1=N[\delta_1^{-1}]$ the elements $\beta(m)$ with $m\in M_2\setminus\mathcal P_\times$ form a basis of $W$, so the quadratic product is onto.
For each $a$ there are unique elements $q_{a,m}\in N_1$, $m\in M_2\setminus\mathcal P_\times$, with $\beta(p_a)=-\sum_mq_{a,m}\beta(m)$; they are given by Cramer's rule.
The forms $Q_a=p_a+\sum_mq_{a,m}\,m$ lie in the kernel of $\beta$, and they form a basis of it, because the monomials outside $\mathcal P_\times$ together with $Q_1,\dots,Q_c$ form a basis of $S_2(N_1)$.
The determinant $\Delta_{\sigma_\times}(q)$ is an element of $N_1$, and we write it as $\delta_2/\delta_1^{s}$ with $\delta_2\in N$ and an integer $s\ge0$.
Then $N'=N_1[\Delta_{\sigma_\times}(q)^{-1}]$.

\smallskip\noindent
Step 2 (a law with integer coefficients).
We define a homomorphism $\psi^\circ\colon N\to\Z$.
Call a monomial of degree two special if it is neither a pivot nor the square of an active variable $x_a$ with $a\le k$.
There are $h-k$ special monomials, and we choose a bijection $j\mapsto m_j$ from $\{k+1,\dots,h\}$ to the set of special monomials.
For $a\ne b$ the monomial $y_ay_b$ is special.
Let $\psi^\circ$ send
\begin{itemize}
\item $\phi_{aaa}$ to $1$ for $a\le k$, and every other $\phi_{abj}$ to $0$;
\item $\beta^j_{m_j}$ to $1$, and $\beta^j_{p_a}$ to $-1$ if $m_j=y_ay_b$ for some $b\ne a$, for $k<j\le h$ and $1\le a\le c$; every other $\beta^j_m$ with $j>k$ to $0$;
\item every $\tau_{ab}$ to $0$.
\end{itemize}
In the law $\mathcal N\otimes_N\Z$ obtained along $\psi^\circ$ the cubic map on the active variables is the diagonal one: $\Phi(x_ax_bx_j)=1$ if $a=b=j\le k$, and $0$ otherwise.
Hence the component of $\beta(x_ax_b)$ along the active vectors $u_1,\dots,u_k$ is $u_a$ if $a=b\le k$, and zero otherwise.
Consequently, along $\psi^\circ$,
\[
\beta(x_a^2)=u_a\ (a\le k),\qquad \beta(m_j)=u_j\ (k<j\le h),\qquad \beta(p_a)=-\sum_{b\ne a}\beta(y_ay_b)\ (1\le a\le c).
\]
The matrix $(\beta^j_m)$ for $m\notin\mathcal P_\times$ is therefore a permutation matrix, and $\psi^\circ(\delta_1)=\pm1$.
So $\psi^\circ$ extends to $N_1$, and by the uniqueness in Step 1 it sends the family $q$ to the family $q^\circ$ of \cref{app:PB1:cross}.
Thus $\psi^\circ(\Delta_{\sigma_\times}(q))=\Delta_{\sigma_\times}(q^\circ)=\pm1$, and $\psi^\circ(\delta_2)=\pm1$.

\smallskip\noindent
Step 3 (purity).
For a prime $p$ the ring $N/pN$ is a polynomial ring over $\F_p$, and the image of $\delta_1\delta_2$ in it is not zero, because its value at the reduction of $\psi^\circ$ modulo $p$ is $\pm1$.
So $N'/pN'=(N/pN)[(\delta_1\delta_2)^{-1}]$ is a localization of a domain at a nonzero element, and $N/pN\to N'/pN'$ is injective.
The ring $N'$ is a domain of characteristic zero, hence torsion-free.
By \cref{src:14.8:lem1}, $N\subseteq N'$ is pure as an inclusion of abelian groups.
This proves (i).

\smallskip\noindent
Step 4 (removing the top corrections).
We work in $\mathcal N\otimes_NN'$.
For each $a$ the element $Q_a(x)$ has component $\beta(Q_a)=0$ in $W$, so $Q_a(x)=\tau_a\ell$ with $\tau_a\in N'$.
Put
\[
x'_1=x_1,\qquad x'_{a+1}=x_{a+1}-\tau_a\,u_1\ (1\le a\le c),\qquad x'_i=x_i\ (i>c+1).
\]
Since $x_1u_1=\ell$, $x_iu_1=0$ for $i\ne1$, $u_1W=0$ and $u_1\ell=0$, the products of the new generators are
\[
x'_1x'_{a+1}=x_1x_{a+1}-\tau_a\,\ell\quad(1\le a\le c),\qquad x'_ix'_j=x_ix_j\ \text{ for all other pairs }\{i,j\},
\]
and $x'_iw=x_iw$ for every $w\in W\oplus N'\ell$.
The coefficient of the pivot $p_b$ in $Q_a$ is $\delta_{ab}$, so
\[
Q_a(x')=Q_a(x)-\tau_a\,\ell=0 .
\]
For $m\in M_2\setminus\mathcal P_\times$ put $[m]=m(x')$.
Its component in $W$ is $\beta(m)$, so the elements $1$, $x'_i$, $[m]$, $\ell$ form a basis of $\mathcal N\otimes_NN'$.
Let $V'$ and $W'$ be the spans of the $x'_i$ and of the $[m]$.
Both $W'$ and the products of two elements of $V'$ lie in $W\oplus N'\ell$, and $V'\subseteq V\oplus W$.
Since $W\oplus N'\ell$ annihilates itself and the product of $V\oplus W$ with it lies in $N'\ell$, the decomposition $N'1\oplus V'\oplus W'\oplus N'\ell$ is a structural law.
Its quadratic product sends $m$ to $[m]$ for $m$ outside $\mathcal P_\times$, and it vanishes on each $Q_a$, so its kernel has the basis $Q_1,\dots,Q_c$.
Its top corrections vanish: $m(x')=[m]$ for $m\notin\mathcal P_\times$, and $p_a(x')=Q_a(x')-\sum_mq_{a,m}[m]=-\sum_mq_{a,m}[m]$.
Its cubic map is $\Phi$, because $x'_i[m]=x'_i\,\beta(m)=x_i\,\beta(m)=\Phi(x_im)\,\ell$.
The determinant $\Delta_{\sigma_\times}(q)$ is a unit of $N'$.
By \cref{app:PB1:graded}(ii) the law is isomorphic to $G_{\sigma_\times}(q,\varphi)$ over $N'$, where $\varphi_m=\Phi(m)$ for $m\in M_3\setminus\mathcal C_\times$.
This is the base change of $G_{\sigma_\times}$ along the homomorphism $U_{\sigma_\times}\to N'$ that sends $q_{a,m}$ to $q_{a,m}$ and $\varphi_m$ to $\Phi(m)$, which proves (ii).
\end{proof}

\begin{proof}[Proof of \cref{app:PB1:band}]
Let $1\le k\le\min(e,h)$ and $0\le c\le\lfloor2e/3\rfloor$; then $c\le e-1$.
An isomorphism of finite free algebras is a change of basis, which acts on the legs of the multiplication tensors by invertible maps, so isomorphic algebras have the same multiplication rate.
By \cref{app:PB1:normalized}(ii) and \cref{app:PB1:chartrate}(i), the multiplication tensors of $\mathcal N\otimes_NN'$ have asymptotic rank at most $n=e+D_e-c+2$ over $N'$.
By \cref{app:PB1:normalized}(i) and \cref{src:2.5} the same bound holds for $\mathcal N$ over $N$.
A normalized law of active rank $k$ over a nonzero commutative ring $A$ is a base change of $\mathcal N$, and base change does not increase the asymptotic rank.
The lower bound is \eqref{eq:src:4.1}.
\end{proof}

No coefficient of the given law is inverted in this proof.
The localization takes place in the universal coefficient ring $N$, and the bound is brought back to $N$ before the given law is substituted.
In particular the theorem holds for normalized laws whose quadratic product is not onto, or whose cubic map has small rank.

\begin{remark}\label{app:PB1:gap1}
\Cref{src:15.2:def1} admits the active rank $k=0$, that is, the zero pairing.
The proof above assumes $k\ge1$, because it uses an active generator $x_1$ and the vector $u_1$ paired with it.
For $k=0$ all products of three elements of $V\oplus W\oplus L$ vanish, and the law is a law with radical of cube zero in the sense of \cref{src:15.1}, with first layer $V$ of rank $e$ and second layer $W\oplus L$ of rank $D_e-c+1$.
When $c\ge1$ this rank lies between $\binom e2-2$ and $D_e$ on the whole band, since $c\le e+3$, and \cref{src:15.1}(b) gives the optimal rate $1+e+D_e-c+1=e+D_e-c+2$.
When $c=0$ and $k=0$ the second layer has rank $D_e+1$, which is outside the range of \cref{src:15.1}, and we have no proof of the optimal rate in this case.
It does not arise from local algebras over a field of type $(1,e,D_e,1)$, because in such an algebra the product of the first and the second radical layer spans the third, so that the pairing is not zero.
\end{remark}

\subsubsection{Laws with onto quadratic product}\label{sec:app:PB1:onto}

We prove \cref{app:PB1:structural}.
Here the pairing has no normal form, and the device of the previous paragraph is not available: there need not be a vector of $W$ that pairs with one generator only.
Instead we work on the universal law of a chart in which the relations carry arbitrary top corrections.
The corrections are removed by moving all the generators by elements of $W$.
The effect of such a move on the corrections is a linear map, the shift map, whose matrix has entries in the coefficient ring of the chart.
We show that the shift map is onto at some point of every chart, in every characteristic.
Then a generic linear combination of its maximal minors can be inverted over a pure extension, and over that extension the shift map has a right inverse.
Over the given base ring we only need that the law has, near each maximal ideal, a basis of relations in some chart.
This follows from the two hypotheses of the theorem.

Let $\sigma=(\mathcal P,\mathcal C)$ be a chart with $U_\sigma\ne0$, and put $\tilde U_\sigma=U_\sigma[\tau_1,\dots,\tau_c]$ with new indeterminates $\tau_a$.
Let $\tilde G_\sigma$ be the algebra over $\tilde U_\sigma$ with the same basis $1$, $x_i$, $[m]$, $\ell$ and the same products as $G_\sigma$, except that for a pivot
\[
x_ix_j=-\sum_{m\in M_2\setminus\mathcal P}q_{a,m}\,[m]+\tau_a\,\ell\qquad\text{if }x_ix_j=p_a .
\]
For a quadratic form $f=\sum_{a\le b}f_{ab}\,x_ax_b$ we write again $f(x)$ for the element $\sum_{a\le b}f_{ab}\,x_ax_b$ of the algebra.

\begin{lemma}\label{app:PB1:nongraded}
\begin{enumerate}[label=(\roman*)]
\item The algebra $\tilde G_\sigma$ is a structural law of type $(1,e,D_e-c,1)$.
Its quadratic product, its pairing and its cubic map are those of $G_\sigma$.
Its top corrections are $\tau_a$ at the pivot $p_a$ and zero at the other monomials, and $Q_a(x)=\tau_a\ell$.
\item Let $C=B1\oplus V\oplus W\oplus B\ell$ be a structural law of type $(1,e,D_e-c,1)$ over a ring $B$, and let $x_1,\dots,x_e$ be a basis of $V$.
Suppose that $\beta$ is onto and that $\ker\beta$ has a basis $Q_1,\dots,Q_c$ of the form of \cref{app:PB1:chart} for which $\Delta_\sigma(q)$ is a unit.
Then $C$ is isomorphic to the base change of $\tilde G_\sigma$ along a homomorphism $\tilde U_\sigma\to B$.
\end{enumerate}
\end{lemma}

\begin{proof}
(i) The components in $W$ of all products are those of $G_\sigma$, and the products with elements of $W$ and with $\ell$ are those of $G_\sigma$.
As in the proof of \cref{app:PB1:graded}(i), the cubic map is $\Phi$, it is symmetric, and the law is structural.
The top corrections may be arbitrary in a structural law.
Finally $Q_a(x)=p_a(x)+\sum_mq_{a,m}[m]=\tau_a\ell$.

(ii) As in the proof of \cref{app:PB1:graded}(ii), the elements $\beta(m)$ with $m\in M_2\setminus\mathcal P$ form a basis of $W$.
Put $[m]=m(x)$ for these monomials.
The component of $[m]$ in $W$ is $\beta(m)$, so $1$, $x_i$, $[m]$, $\ell$ is a basis of $C$, and, as in Step 4 of the proof of \cref{app:PB1:normalized}, the span $W'$ of the $[m]$ gives a structural decomposition $B1\oplus V\oplus W'\oplus B\ell$ with the same quadratic product and the same cubic map.
The component of $Q_a(x)$ in $W$ is $\beta(Q_a)=0$, so $Q_a(x)=\tau_a\ell$ for some $\tau_a\in B$, and
\[
p_a(x)=Q_a(x)-\sum_mq_{a,m}\,m(x)=-\sum_mq_{a,m}[m]+\tau_a\ell .
\]
For $m\notin\mathcal P$ the product of generators $m(x)$ is $[m]$.
The products $x_i[m]$ are $\Phi'(x_im)\ell$, where $\Phi'$ is the cubic map of $C$, and by \cref{app:PB1:cubic} the form $\Phi'$ is determined by its values $\varphi_m$ outside $\mathcal C$.
So the products of the basis are those of $\tilde G_\sigma$ under the homomorphism that sends $q$, $\varphi$ and $\tau_a$ to the corresponding elements of $B$.
\end{proof}

We now describe the effect of moving the generators.
Let $B$ be a $\tilde U_\sigma$-algebra, and consider $\tilde G_\sigma\otimes B$.
For $\eta=(\eta_1,\dots,\eta_e)\in W^e$ put $x'_i=x_i+\eta_i$.
Since $W$ annihilates $W\oplus B\ell$, a quadratic form $f$ satisfies
\begin{equation}\label{eq:PB1:shift}
f(x')-f(x)=\sum_{i=1}^e(\partial_if)(x)\,\eta_i ,
\end{equation}
where $\partial_if$ is the partial derivative of $f$, a linear form, and $(\partial_if)(x)\in V$.
Indeed, for $f=\sum_{a\le b}f_{ab}x_ax_b$ both sides equal $\sum_{a\le b}f_{ab}(x_a\eta_b+x_b\eta_a)$.
The right side of \eqref{eq:PB1:shift} lies in $B\ell$, and it is linear in $\eta$.
We write it as $\mathcal S_f(\eta)\,\ell$.
For $\eta_i=\sum_m\eta_{i,m}[m]$ we have
\[
\mathcal S_f(\eta)=\sum_{i=1}^e\sum_{m\in M_2\setminus\mathcal P}\Phi\bigl((\partial_if)\,m\bigr)\,\eta_{i,m}.
\]
The shift map is the linear map
\[
\mathcal S\colon B^{\,e(D_e-c)}\to B^{\,c},\qquad \eta\longmapsto\bigl(\mathcal S_{Q_1}(\eta),\dots,\mathcal S_{Q_c}(\eta)\bigr).
\]
Its matrix has entries in $U_\sigma$, and we denote by $\mathcal S$ this matrix as well.

\begin{lemma}\label{app:PB1:shift}
\begin{enumerate}[label=(\roman*)]
\item In $\tilde G_\sigma\otimes B$, let $x'_i=x_i+\eta_i$ with $\eta\in W^e$, and let $[m]'=m(x')$ for $m\in M_2\setminus\mathcal P$.
Then the elements $1$, $x'_i$, $[m]'$, $\ell$ form a basis, and in this basis the law is the base change of $\tilde G_\sigma$ along the homomorphism that sends $q$ and $\varphi$ to their images in $B$ and $\tau$ to $\tau+\mathcal S(\eta)$.
\item Let $F$ be an algebraically closed field with $U_\sigma\otimes F\ne0$.
Some $c\times c$ minor of $\mathcal S$ is a nonzero element of $U_\sigma\otimes F$.
\end{enumerate}
\end{lemma}

\begin{proof}
(i) Since $W$ annihilates $W\oplus B\ell$, the product of two of the new generators differs from that of the old ones by an element of $B\ell$, and $x'_iw=x_iw$ for $w\in W\oplus B\ell$.
The element $[m]'$ has component $\beta(m)$ in $W$.
As in Step 4 of the proof of \cref{app:PB1:normalized}, the new elements form a basis and give a structural decomposition with the same quadratic product and the same cubic map.
The top corrections vanish at the monomials outside $\mathcal P$, and at the pivots $p_a(x')=-\sum_mq_{a,m}[m]'+Q_a(x')$, where $Q_a(x')=(\tau_a+\mathcal S_{Q_a}(\eta))\ell$ by \eqref{eq:PB1:shift}.

(ii) We give an intrinsic description of the rank of $\mathcal S$.
Recall the variety $\mathfrak G$ of Step 5 of the proof of \cref{app:PB1:descent}, whose points are the pairs $(K,\Phi)$ with $\dim K=c$, independent products $S_1(F)K$, and $\Phi$ vanishing on them.
For such a pair let
\[
\mathcal S_{K,\Phi}\colon\Hom\bigl(S_1(F),S_2(F)/K\bigr)\to\Hom(K,F),\qquad
\eta\longmapsto\Bigl(Q\mapsto\sum_{i=1}^e\Phi\bigl((\partial_iQ)\,\hat\eta_i\bigr)\Bigr),
\]
where $\hat\eta_i\in S_2(F)$ is any quadratic form whose class is $\eta(x_i)$.
The value does not depend on the choice of $\hat\eta_i$, because $\Phi$ vanishes on the products of linear forms with elements of $K$.
At a point of $\mathfrak G_\sigma$ the matrix of $\mathcal S_{K,\Phi}$ in the bases given by the classes of the monomials outside $\mathcal P$ and by the basis $Q_1,\dots,Q_c$ of $K$ is the value of the matrix $\mathcal S$ at the corresponding homomorphism $U_\sigma\to F$.
So the set of the points of $\mathfrak G$ at which $\mathcal S_{K,\Phi}$ has rank $c$ is open in $\mathfrak G$, and on $\mathfrak G_\sigma$ it is the set where some $c\times c$ minor of $\mathcal S$ does not vanish.

This open set is not empty.
Let $K^\circ$ be the span of the forms $Q^\circ_1,\dots,Q^\circ_c$ of \cref{app:PB1:cross}, and let $\Phi^\circ$ be the linear form with $\Phi^\circ(x_1^3)=1$ and $\Phi^\circ(m)=0$ for every other monomial $m$ of degree three.
The products $x_iQ^\circ_a$ are independent by \cref{app:PB1:cross}, and $\Phi^\circ$ vanishes on them, because each of their monomials contains a variable $y_a$.
So $(K^\circ,\Phi^\circ)$ is a point of $\mathfrak G$.
Let $\lambda\in F^c$, and let $\eta$ send $y_a$ to $\lambda_a$ times the class of $x_1^2$, and the other variables to zero.
We have $\Phi^\circ(x_ix_1^2)=\delta_{i1}$, and the coefficient of $x_1$ in the linear form $\partial_{y_a}Q^\circ_b$ is $\delta_{ab}$.
Hence
\[
\mathcal S_{K^\circ,\Phi^\circ}(\eta)(Q^\circ_b)=\sum_{a=1}^c\lambda_a\,\Phi^\circ\bigl((\partial_{y_a}Q^\circ_b)\,x_1^2\bigr)=\lambda_b ,
\]
and $\mathcal S_{K^\circ,\Phi^\circ}$ is onto.

The variety $\mathfrak G$ is irreducible, and $\mathfrak G_\sigma$ is a nonempty open subset of it, because $U_\sigma\otimes F$ is a nonzero localization of a polynomial ring over an infinite field and therefore has points.
So $\mathfrak G_\sigma$ meets the open set of the first paragraph.
At a common point some $c\times c$ minor of $\mathcal S$ does not vanish, and this minor is therefore a nonzero element of $U_\sigma\otimes F$.
\end{proof}

\begin{proposition}\label{app:PB1:corrections}
Let $1\le c\le\lfloor2e/3\rfloor$ and let $\sigma$ be a chart with $U_\sigma\ne0$.
Let $\mu_1,\dots,\mu_R\in U_\sigma$ be the $c\times c$ minors of $\mathcal S$, let $\lambda_1,\dots,\lambda_R$ be new indeterminates, and put
\[
\mathfrak f=\sum_{r=1}^R\lambda_r\mu_r,\qquad \tilde U'_\sigma=\tilde U_\sigma[\lambda_1,\dots,\lambda_R]\bigl[\mathfrak f^{-1}\bigr].
\]
\begin{enumerate}[label=(\roman*)]
\item The inclusion $\tilde U_\sigma\subseteq\tilde U'_\sigma$ is pure as an inclusion of abelian groups.
\item The law $\tilde G_\sigma\otimes\tilde U'_\sigma$ is isomorphic to $G_\sigma\otimes_{U_\sigma}\tilde U'_\sigma$.
\item The law $\tilde G_\sigma$ has multiplication rate at most $n=e+D_e-c+2$ over $\tilde U_\sigma$.
\end{enumerate}
\end{proposition}

\begin{proof}
(i) Let $p$ be a prime.
If $U_\sigma/pU_\sigma=0$, then $\tilde U_\sigma/p\tilde U_\sigma=0$ and there is nothing to prove.
Otherwise $U_\sigma/pU_\sigma$ is a domain, a localization of a polynomial ring over $\F_p$.
Let $F$ be an algebraic closure of $\F_p$; then $U_\sigma\otimes F\ne0$, and by \cref{app:PB1:shift}(ii) some minor $\mu_r$ is not zero in $U_\sigma\otimes F$, hence not zero in $U_\sigma/pU_\sigma$.
So $\mathfrak f$ is a nonzero element of the domain $(U_\sigma/pU_\sigma)[\tau,\lambda]$, of which $\tilde U'_\sigma/p\tilde U'_\sigma$ is the localization at $\mathfrak f$.
The maps $\tilde U_\sigma/p\to(U_\sigma/p)[\tau,\lambda]\to\tilde U'_\sigma/p$ are injective.
The ring $\tilde U'_\sigma$ is a domain of characteristic zero, since $\mathfrak f\ne0$ by the same argument over an algebraic closure of $\Q$, and so it is torsion-free.
By \cref{src:14.8:lem1} the inclusion is pure as an inclusion of abelian groups.

(ii) For $r=1,\dots,R$ let $J_r$ be the set of the $c$ columns of the minor $\mu_r$, let $\mathcal S_r$ be the corresponding square submatrix, and let $\mathcal E_r$ be the matrix with $e(D_e-c)$ rows and $c$ columns that places a vector of $B^c$ in the coordinates $J_r$.
Then $\mathcal S\mathcal E_r=\mathcal S_r$ and $\mathcal S_r\operatorname{adj}(\mathcal S_r)=\mu_rI_c$, where $\operatorname{adj}$ denotes the adjugate matrix.
Hence the matrix
\[
\mathcal R=\mathfrak f^{-1}\sum_{r=1}^R\lambda_r\,\mathcal E_r\operatorname{adj}(\mathcal S_r)
\]
over $\tilde U'_\sigma$ satisfies $\mathcal S\mathcal R=I_c$.
Let $\eta\in W^e$ be the vector with coordinates $-\mathcal R(\tau_1,\dots,\tau_c)^{\mathsf T}$.
By \cref{app:PB1:shift}(i) the law $\tilde G_\sigma\otimes\tilde U'_\sigma$, in the basis $1$, $x_i+\eta_i$, $m(x+\eta)$, $\ell$, is the base change of $\tilde G_\sigma$ in which $\tau$ is replaced by $\tau+\mathcal S(\eta)=0$.
This is the base change of $G_\sigma$ along $U_\sigma\to\tilde U'_\sigma$.

(iii) By (ii) and \cref{app:PB1:chartrate}(i) the law $\tilde G_\sigma\otimes\tilde U'_\sigma$ has rate at most $n$ over $\tilde U'_\sigma$.
By (i) and \cref{src:2.5} the bound descends to $\tilde U_\sigma$.
\end{proof}

When $c=0$ there are no pivots and no corrections, $\tilde G_\sigma=G_\sigma$, and (iii) is \cref{app:PB1:chartrate}(i).

\begin{proof}[Proof of \cref{app:PB1:structural}]
Let $C=A1\oplus V\oplus W\oplus A\ell$ satisfy the hypotheses, and fix a basis $x_1,\dots,x_e$ of $V$.
By \cref{src:3.1} the asymptotic rank over $A$ is the largest of the asymptotic ranks over the local rings $A_{\mathfrak m}$ at the maximal ideals $\mathfrak m$ of $A$.
Fix $\mathfrak m$, with residue field $\kappa$.
It suffices to find an element $s\notin\mathfrak m$ such that the multiplication rate of $C$ over $A_s$ is at most $n$, since $A_{\mathfrak m}$ is a localization of $A_s$.

Since $\beta$ is onto a free module, it splits, and its kernel $K$ is a direct summand of $S_2(A)$ that is projective of rank $c$, as recalled in \cref{src:15.1:def2}.
So there is $s_0\notin\mathfrak m$ such that $K_{s_0}$ is free of rank $c$, with a basis $Q'_1,\dots,Q'_c$.
Because $K$ is a direct summand, the images of the $Q'_a$ in $S_2(\kappa)$ are linearly independent.
Choose a set $\mathcal P$ of $c$ monomials of degree two on which the matrix of their coefficients is invertible over $\kappa$.
Its determinant lies in $A_{s_0}$ and is not in $\mathfrak mA_{s_0}$, so it becomes a unit after replacing $s_0$ by a suitable multiple $s_1\notin\mathfrak m$.
Multiplying by the inverse of this matrix gives a basis $Q_1,\dots,Q_c$ of $K_{s_1}$ of the form of \cref{app:PB1:chart}, with coefficients $q_{a,m}\in A_{s_1}$.
By the condition of independent consequences the $ce$ products of the images of the $Q_a$ with the variables are linearly independent over $\kappa$.
So the matrix of their coefficients has a nonzero minor of size $ce$ over $\kappa$, on some set $\mathcal C$ of cubic monomials.
For the chart $\sigma=(\mathcal P,\mathcal C)$ the determinant $\Delta_\sigma(q)$ is not in $\mathfrak mA_{s_1}$, and it becomes a unit after replacing $s_1$ by a multiple $s\notin\mathfrak m$.

Over $A_s$ the quadratic product of $C$ is onto, and its kernel $K_s$ has the basis $Q_1,\dots,Q_c$ in the chart $\sigma$, with $\Delta_\sigma(q)$ a unit.
In particular $U_\sigma\ne0$.
By \cref{app:PB1:nongraded}(ii), $C\otimes_AA_s$ is isomorphic to a base change of $\tilde G_\sigma$, and by \cref{app:PB1:corrections}(iii) for $c\ge1$, or by \cref{app:PB1:chartrate}(i) for $c=0$, its multiplication rate is at most $n$.
This gives the upper bound over $A$, and \eqref{eq:src:4.1} gives the lower bound.
\end{proof}

No element of the given ring $A$ is inverted in this proof other than the elements $s$, which only localize $A$ at its maximal ideals.
The shift map is inverted over the universal ring $\tilde U'_\sigma$, and the bound is descended to $\tilde U_\sigma$ before the given law is substituted.
So the theorem applies when the shift map of the given law has small rank, for instance when its pairing is zero in some fiber.
The hypotheses themselves are used in every residue field at a maximal ideal: they are what makes a chart available near each point of $\Spec A$.
For a law whose quadratic product fails to be onto, or whose relations have dependent cubic consequences, in some residue field, \cref{app:PB1:structural} makes no assertion.

\subsubsection{Smoothability over fields}\label{sec:app:PB1:fields}

It remains to prove \cref{app:PB1:smoothable}.
Over a field the radical filtration of a local algebra gives a structural law, and a basis adapted to the rank of the pairing makes it normalized.
So the algebra is a specialization of a universal normalized law.
On a dense open set of the parameters this law is isomorphic to a graded law of the chart with shared cross pivots, which is smoothable by \cref{app:PB1:chartrate}(ii).
Since the smoothable laws form a closed set, all specializations are smoothable.

\begin{proof}[Proof of \cref{app:PB1:smoothable}]
Let $F_0$ be a field and $B_0$ a finite local $F_0$-algebra with radical $\mathfrak m_0$ and radical Hilbert function $(1,e,D_e-c,1)$, where $0\le c\le\lfloor2e/3\rfloor$.
The first entry $1$ is the dimension of $B_0/\mathfrak m_0$, so the residue field of $B_0$ is $F_0$.
Let $F$ be an algebraic closure of $F_0$ and $B=B_0\otimes_{F_0}F$.
The ideal $\mathfrak m=\mathfrak m_0\otimes_{F_0}F$ is nilpotent and $B/\mathfrak m=F$, so $B$ is local with radical $\mathfrak m$.
Moreover $\mathfrak m^i=\mathfrak m_0^i\otimes_{F_0}F$, so $B$ has the same radical Hilbert function.
We show that $B$ is smoothable.

Put $h=D_e-c$.
Choose a basis $\ell$ of $\mathfrak m^3$, a complement $W$ of $\mathfrak m^3$ in $\mathfrak m^2$, and a complement $V$ of $\mathfrak m^2$ in $\mathfrak m$, so that $\dim V=e$ and $\dim W=h$.
Then $VV\subseteq\mathfrak m^2=W\oplus F\ell$, $VW\subseteq\mathfrak m^3=F\ell$, $W^2\subseteq\mathfrak m^4=0$ and $\ell\mathfrak m\subseteq\mathfrak m^4=0$.
So $B=F1\oplus V\oplus W\oplus F\ell$ is a structural law of type $(1,e,h,1)$.
Let $k$ be the rank of its pairing $\mu\colon W\to\Hom(V,F\ell)$.
Over a field there are bases $x_1,\dots,x_e$ of $V$ and $u_1,\dots,u_h$ of $W$ in which the bilinear map $V\times W\to F\ell$ has the matrix with $k$ entries $\ell$ in the places $(i,i)$, $i\le k$, and zeros elsewhere.
So $B$ is a normalized law of active rank $k$.
We have $k\ge1$: the products $\mathfrak m\cdot\mathfrak m^2=VW$ span $\mathfrak m^3\ne0$.
Also $k\le\min(e,h)$.

The law $B$ is the base change of the universal normalized law $\mathcal N$ of active rank $k$ along a homomorphism $N\to F$, that is, a point of the affine space $\Spec N(F)$ of the coefficients.
The structure constants of $\mathcal N$ in the basis $1$, $x_i$, $u_j$, $\ell$ are elements of $N$, so the points whose law is smoothable form a closed subset of this affine space, as in Step 7 of the proof of \cref{app:PB1:descent}.
Let $\delta_1\delta_2$ be the element of \cref{app:PB1:normalized}.
At a point where it does not vanish the point extends to a homomorphism $N'\to F$, and by \cref{app:PB1:normalized}(ii) the law is isomorphic to a graded law of the chart $\sigma_\times$ over $F$.
Such a law is smoothable by \cref{app:PB1:chartrate}(ii), and smoothability does not depend on the basis.
So the closed set of smoothable points contains the open set where $\delta_1\delta_2\ne0$.
This open set is not empty: the homomorphism $\psi^\circ$ of Step 2 of the proof of \cref{app:PB1:normalized}, followed by $\Z\to F$, is a point of it.
An affine space over $F$ is irreducible, so the open set is dense, and every point is smoothable.
In particular $B$ is smoothable, and $B_0$ is geometrically smoothable.
\end{proof}

By \cref{src:4.1:lem2} it follows that the multiplication tensors of $B$ have border rank at most its length over $F$, and that their asymptotic rank over $F$ equals the length.
The proof covers every rank $k$ of the pairing that occurs in a local algebra of the given radical Hilbert function.

\subsection{The further rows and the additional pairs}\label{sec:app:PB2}

This subsection proves the two positive statements of \cref{src:15.2} that lie beyond the band $c\le\lfloor2e/3\rfloor$ of \cref{sec:app:PB1}.
The first is part (ii), the row $c=\lfloor2e/3\rfloor+1$ for the embedding dimensions $e$ that are not divisible by three.
The second is part (v), the seventeen pairs $(e,c)$ of \cref{tab:S08:one-top-pairs}.
In both cases the claim is that the conclusions (i), (iii) and (iv) of the theorem hold at the given pair $(e,c)$.

The band was obtained from points on products of the curves $xz=1$ and $\{xz=1,\ wz=x^2+x\}$.
A product of such curves in $e$ coordinates carries at most $\lfloor2e/3\rfloor$ equations.
A larger value of $c$ needs a factor that has more equations for its coordinates.
For the rows of (ii) one factor is a curve in four coordinates with three equations, or a curve in five coordinates with four equations.
The method is then the one of the band.
One looks for points on the product, as many as there are functions of degree at most two, at which the functions of degree at most three are separated by their values and their first derivatives.
There is less room than on the band.
The number of points that the induction on supports requires must again not exceed the number of functions of degree at most two, and this decides the shape of the grids.
For $e\equiv1\pmod 3$ the grids of the band are replaced by grids with fewer points.
For $e\equiv2\pmod 3$ the curves in three coordinates have to be grouped in twos and threes, and the grids are formed from points of these groups.

For the pairs of (v) no choice of points on a fixed variety can work, because the points have too few tangent directions (\cref{app:PB2:count}).
These pairs are obtained by letting the quadrics move as well.
The homogeneous parts of degree two of the quadrics stay fixed, the coefficients of their terms of degree at most one vary, and the points follow.
Whether the directions gained in this way suffice is a question about the rank of one matrix for each pair $(e,c)$ and each characteristic.
We have no uniform answer.
For the seventeen pairs the rank is certified by exact computation.

The subsection is organized as follows.
\Cref{sec:app:PB2:graphs} describes the factors and their functions.
\Cref{sec:app:PB2:witness} defines a witness for a pair $(e,c)$: quadrics, points on them and weights for which the matrix just mentioned has full rank.
It proves that witnesses in every characteristic give the rate of all graded laws.
This extends the descent from a configuration of points in \cref{sec:app:PB1} in three respects.
Firstly, the matrix has additional columns, which come from the coefficients of the quadrics.
Secondly, the variety on which the points lie may be disconnected or finite.
Thirdly, the case $c=e$ is allowed.
\Cref{sec:app:PB2:descent} passes from the graded laws to the three conclusions.
For $c<e$ this passage is close to the one in \cref{sec:app:PB1}; we give it in a form that also covers $c=e$.
The outcome is \cref{app:PB2:criterion}.
The rows are then proved in \cref{sec:app:PB2:rowsec} and the pairs in \cref{sec:app:PB2:pairsec}.

\subsubsection{Notation, graded laws and the three conclusions}\label{sec:app:PB2:notation}

We keep the notation of \cref{sec:src:15.1} and of \cref{sec:app:PB1}, and we recall what we use.
The integers $e\ge1$ and $c$ are fixed, with $1\le c\le e$.
We put $h=D_e-c$ and
\[
n_2=1+e+D_e-c,\qquad n_3=n_2+C_e-ce=\binom{e+3}{3}-c(e+1),\qquad n=n_2+1=e+h+2 .
\]
So $n$ is the length of a law of type $(1,e,h,1)$.
The number $n_2$ is the number of monomials of degree at most two in $e$ variables less $c$, and $n_3$ is the number of monomials of degree at most three less $c(e+1)$.
The letters $x_1,\dots,x_e$ denote variables, and also a basis of the first layer $V$ of a law.
For a ring $B$ we write $S_d(B)$ for the free $B$-module of forms of degree $d$ in $x_1,\dots,x_e$, so that $\Sym^2V=S_2(B)$ and $\Sym^3V=S_3(B)$ for a structural law over $B$.
We write $M_d$ for the set of monomials of degree $d$ and $M_{\le d}$ for the set of monomials of degree at most $d$.
A linear form on $S_3(B)$ is given by its values on the monomials of $M_3$; no multinomial coefficient is divided out.
Partial derivatives of polynomials are formal derivatives, so that all formulas hold in every characteristic.

The graded laws are the laws of the given type whose quadratic product is onto, whose relations have independent consequences, and whose top corrections vanish.
They are written in coordinates by means of pivots.
A chart is a pair $\sigma=(\mathcal P,\mathcal C)$ of a list $\mathcal P=(p_1,\dots,p_c)$ of $c$ distinct monomials of degree two, the quadratic pivots, and a set $\mathcal C$ of $ce$ monomials of degree three, the cubic pivots.
Let $B$ be a ring and let $q=(q_{a,m})$ be elements of $B$, indexed by $1\le a\le c$ and $m\in M_2\setminus\mathcal P$.
Put
\[
Q_a=p_a+\sum_{m\in M_2\setminus\mathcal P}q_{a,m}\,m\ \in S_2(B)\qquad(1\le a\le c),
\]
and let $\Delta_\sigma(q)\in B$ be the determinant of the square matrix of the coefficients of the $ce$ cubic forms $x_iQ_a$ at the monomials of $\mathcal C$, the rows and columns being taken in a fixed order.
Suppose that $\Delta_\sigma(q)$ is a unit.
Then for every family $\varphi=(\varphi_m)$ of elements of $B$ indexed by $m\in M_3\setminus\mathcal C$ there is one and only one linear form $\Phi\colon S_3(B)\to B$ such that
\begin{equation}\label{eq:PB2:Phi}
\Phi(m)=\varphi_m\quad(m\in M_3\setminus\mathcal C),\qquad\Phi(x_iQ_a)=0\quad(1\le i\le e,\ 1\le a\le c).
\end{equation}
Indeed the values $\Phi(m)$ with $m\in\mathcal C$ are the unknowns of a system of $ce$ linear equations whose determinant is $\Delta_\sigma(q)$.
The graded law $G_\sigma(q,\varphi)$ is the free $B$-module with the basis
\[
1,\qquad x_1,\dots,x_e,\qquad[m]\ \ (m\in M_2\setminus\mathcal P),\qquad\ell ,
\]
and with the commutative product for which $1$ is the unit and
\begin{equation}\label{eq:PB2:gradedlaw}
x_ix_j=
\begin{cases}
[x_ix_j]&\text{if }x_ix_j\notin\mathcal P,\\[2pt]
-\sum_{m\in M_2\setminus\mathcal P}q_{a,m}\,[m]&\text{if }x_ix_j=p_a,
\end{cases}
\qquad
x_i\,[m]=\Phi(x_im)\,\ell ,
\end{equation}
all other products of two basis elements different from $1$ being zero.
Let $V$ be the span of the $x_i$ and $W$ the span of the $[m]$.
The quadratic product of $G_\sigma(q,\varphi)$ is the map $\beta\colon S_2(B)\to W$ with $\beta(m)=[m]$ for $m\notin\mathcal P$ and $\beta(Q_a)=0$.
It is onto and its kernel has the basis $Q_1,\dots,Q_c$.
Since $\Phi$ vanishes on the forms $x_iQ_a$, we have $x\,\beta(f)=\Phi(xf)\ell$ for all $x\in V$ and $f\in S_2(B)$.
So the cubic array $(x,y,z)\mapsto\Phi(xyz)\ell$ is symmetric, and by the remarks that precede \cref{src:15.1:def2} the product is associative.
Thus $G_\sigma(q,\varphi)$ is a structural law of type $(1,e,h,1)$ with onto quadratic product, with independent consequences because $\Delta_\sigma(q)$ is a unit, with zero top corrections and with cubic map $\Phi$.
Conversely, let $C=B1\oplus V\oplus W\oplus B\ell$ be a structural law of this type with a basis $x_1,\dots,x_e$ of $V$, such that $\beta$ is onto, the top corrections vanish, and $\ker\beta$ has a basis $Q_1,\dots,Q_c$ of the above form with $\Delta_\sigma(q)$ a unit.
Then the elements $\beta(m)$ with $m\in M_2\setminus\mathcal P$ form a basis of $W$, the cubic map of $C$ satisfies \eqref{eq:PB2:Phi} with $\varphi_m$ its value at $m$, and $C$ is isomorphic to $G_\sigma(q,\varphi)$ by $x_i\mapsto x_i$, $\beta(m)\mapsto[m]$, $\ell\mapsto\ell$.

Let now the $q_{a,m}$ and the $\varphi_m$ be indeterminates, and put
\[
U_\sigma=\Z\bigl[q_{a,m}\bigr]\bigl[\Delta_\sigma(q)^{-1}\bigr]\bigl[\varphi_m\bigr].
\]
The universal graded law of the chart is $G_\sigma=G_\sigma(q,\varphi)$ over $U_\sigma$, and every graded law of the chart over a ring $B$ is its base change along the homomorphism $U_\sigma\to B$ given by the parameters.
The ring $U_\sigma$ is a localization of a polynomial ring over $\Z$.
It is zero when the polynomial $\Delta_\sigma(q)$ is zero, and for a prime $p$ the ring $U_\sigma/pU_\sigma$ is a domain or zero.

As in \cref{sec:src:15.1}, a finite free algebra of rank $n$ over a nonzero ring $A$ has optimal multiplication rate if $\tR_A(M_C^{(m)})=n$ for every fixed $m\ge3$.
The lower bound is always \eqref{eq:src:4.1}, so that only the upper bound has to be proved.
We give a name to the conclusions of \cref{src:15.2} at one pair.

\begin{definition}\label{app:PB2:concl}
Let $1\le c\le e$ and $h=D_e-c\ge1$.
We say that the positive conclusions hold at $(e,c)$ if the following three statements are true.
\begin{enumerate}[label=(\alph*)]
\item For every nonzero commutative ring $A$ and every $k$ with $1\le k\le\min(e,h)$, every normalized law of type $(1,e,h,1)$ over $A$ whose pairing has active rank $k$, in the sense of \cref{src:15.2:def1}, has optimal multiplication rate over $A$.
\item For every nonzero commutative ring $A$, every structural law of type $(1,e,h,1)$ over $A$ that has onto quadratic product and satisfies the condition of independent consequences of \cref{src:15.1:def2} has optimal multiplication rate over $A$.
Its pairing and its top corrections are arbitrary.
\item Over every algebraically closed field, every local algebra with radical Hilbert function $(1,e,h,1)$ is smoothable.
\end{enumerate}
\end{definition}

Statement (a) is the conclusion of part (i) of \cref{src:15.2} at the pair $(e,c)$, statement (b) is that of part (iii), and statement (c) is that of part (iv).
For (c), a local algebra over an arbitrary field whose radical layers have the dimensions $1,e,h,1$ has residue field equal to the base field.
After extension of scalars to an algebraic closure it is a local algebra with the same Hilbert function, so (c) says that it is geometrically smoothable.
Normalized laws of active rank zero are not included in (a); they are algebras with radical of cube zero, and \cref{app:PB2:rank0} explains why \cref{src:15.1} covers them.

\subsubsection{Chains, lines and pairs of points}\label{sec:app:PB2:graphs}

The points of a witness lie on a product of factors of a few kinds, which we call blocks as in \cref{sec:app:PB1}.
A block has some coordinates and, on them, equations of degree two.
Three properties of a product of blocks are needed.
At each of its points the equations can be solved for some of the coordinates in terms of the others.
The functions of degree at most three on the product have an explicit basis of monomials.
And the quadratic parts of the equations have linearly independent multiples of degree three, which is the condition of independent consequences for the graded laws that the product produces.
This paragraph defines the blocks and proves the three properties.

Let $F$ be a field.
\begin{itemize}
\item A block of type $0$ has one coordinate $y$ and the equation $y^2=y$.
It consists of the two points $y=0$ and $y=1$.
\item A block of type $1$ has one coordinate $v$ and no equation.
It is the affine line.
\item A chain of length $a\ge2$ has the coordinates $x,z,w_2,\dots,w_{a-1}$ and $a-1$ equations.
To write them we put $w_0=x$ and $w_1=z$, and for $2\le j\le a-1$ we let $\pi(j)$ be the index $0$ if $j=2$ and the index $j-1$ if $j\ge3$.
The equations are
\begin{equation}\label{eq:PB2:chain}
xz=1,\qquad w_jz=w_{\pi(j)}^2+\epsilon_jw_{\pi(j)}\quad(2\le j\le a-1),
\end{equation}
where each $\epsilon_j$ is $0$ or $1$; we call $\epsilon_2,\dots,\epsilon_{a-1}$ the lower terms of the chain.
\end{itemize}
The first equation of a chain gives $x\ne0$ and $z=x^{-1}$, and the others then give $w_2=x(x^2+\epsilon_2x)$, $w_3=x(w_2^2+\epsilon_3w_2)$, and so on.
So the chain is a curve, parametrized by $s\in F^\times$ through
\begin{equation}\label{eq:PB2:param}
x=s,\qquad z=s^{-1},\qquad w_j=s\bigl(w_{\pi(j)}^2+\epsilon_jw_{\pi(j)}\bigr)\quad(2\le j\le a-1).
\end{equation}
Four chains have names.
The chain of length two is the hyperbola $xz=1$, the block of type $2$ of \cref{sec:app:PB1}.
The chain of length three with $\epsilon_2=1$ is the block of type $3$ of \cref{sec:app:PB1}: its coordinates are $(x,z,w)$ with $w=w_2$, its equations are $xz=1$ and $wz=x^2+x$, and $w=s^3+s^2$.
The block of type $4$ is the chain of length four with lower terms $(1,0)$,
\[
xz=1,\qquad w_2z=x^2+x,\qquad w_3z=w_2^2,\qquad\text{so that}\quad w_3=s\,w_2^2=s^7+2s^6+s^5 .
\]
The block of type $5$ is the chain of length five with lower terms $(1,0,1)$; it has the further equation $w_4z=w_3^2+w_3$, so that $w_4=s(w_3^2+w_3)$.
A chain all of whose lower terms are $1$ is called a full chain.
The lower terms do not change the quadratic parts of the equations.
They are present because of the small characteristics.
In the block of type $3$, for instance, the derivative of $s^3$ vanishes in characteristic three and that of $s^2$ in characteristic two, and $w$ contains both powers.

In a block of type $1$ the coordinate $v$ is called free, and so is the coordinate $x$ of a chain.
The coordinates $z$ and $w_j$ of a chain and the coordinate $y$ of a block of type $0$ are called dependent.
A block has as many dependent coordinates as equations.
The parameter of a block is $v$ for type $1$ and $s=x$ for a chain; a block of type $0$ has no parameter.

\begin{lemma}\label{app:PB2:block}
Consider a chain of length $a$ over a field $F$.
\begin{enumerate}[label=(\roman*)]
\item At every point of the chain the square matrix of the partial derivatives of the $a-1$ equations \eqref{eq:PB2:chain} with respect to the dependent coordinates $z,w_2,\dots,w_{a-1}$ is lower triangular with diagonal entries $x,z,\dots,z$.
Its determinant $xz^{a-2}=s^{3-a}$ is not zero.
\item In the parametrization \eqref{eq:PB2:param} each coordinate is a Laurent polynomial in $s$ with integer coefficients.
Its term of highest exponent has the coefficient $1$, and the highest exponents of $x,z,w_2,\dots,w_{a-1}$ are
\[
1,\quad-1,\quad3,\quad7,\quad\dots,\quad2^{a-1}-1 .
\]
\end{enumerate}
For a block of type $0$ the derivative of $y^2-y$ with respect to $y$ is $2y-1$, which is $-1$ at $y=0$ and $1$ at $y=1$.
\end{lemma}

\begin{proof}
(i) The derivative of $xz-1$ with respect to $z$ is $x$, and this equation contains no coordinate $w_j$.
The equation $w_jz-w_{\pi(j)}^2-\epsilon_jw_{\pi(j)}$ has the derivative $z$ with respect to $w_j$ and the derivative $w_j$ with respect to $z$.
Besides these it contains only the coordinate $w_{\pi(j)}$, which is the free coordinate $x$ if $j=2$ and the earlier dependent coordinate $w_{j-1}$ if $j\ge3$.
So the matrix is lower triangular for the order $z,w_2,\dots,w_{a-1}$ of the coordinates and the corresponding order of the equations.
On the chain $x=s$ and $z=s^{-1}$.

(ii) This holds for $x=s$ and $z=s^{-1}$.
If $w_{\pi(j)}$ is a Laurent polynomial with integer coefficients whose highest term is $s^E$ with $E\ge1$, then $s(w_{\pi(j)}^2+\epsilon_jw_{\pi(j)})$ has integer coefficients and the highest term $s^{2E+1}$.
For $j=2$ we have $E=1$ and $2E+1=3$, and if $E=2^{j-1}-1$ then $2E+1=2^j-1$.
\end{proof}

We call the exponent in (ii) the highest exponent of the coordinate.
A monomial in the coordinates of a chain is a Laurent polynomial in $s$ whose term of highest exponent has the coefficient $1$, and its highest exponent is the sum of the highest exponents of its factors.
The next lemma selects, among the monomials, a basis of the functions of each degree.
It holds over an arbitrary ring and in every degree, and it does not depend on the lower terms.

\begin{lemma}\label{app:PB2:chain}
Let $R$ be a nonzero commutative ring and consider a chain of length $a\ge2$.
For $d\ge0$ let $\mathcal F_d\subseteq R[s,s^{-1}]$ be the $R$-module spanned by the monomials of degree at most $d$ in the coordinates $x,z,w_2,\dots,w_{a-1}$, expressed through \eqref{eq:PB2:param}.
List all the monomials by increasing degree, and in a fixed order within each degree.
Call a monomial selected if its highest exponent is different from the highest exponents of all the monomials that precede it in the list.
\begin{enumerate}[label=(\roman*)]
\item For every $d$ the selected monomials of degree at most $d$ form a basis of the $R$-module $\mathcal F_d$.
\item The number of selected monomials of degree exactly $d$ is
\[
H_a(d)=\sum_{j=0}^{\min(d,\,a-1)}\binom{a-1}{j}.
\]
For $d=0,1,2,3$ this number is $1$, $a$, $\binom{a+1}{2}-(a-1)$ and $\binom{a+2}{3}-a(a-1)$.
\end{enumerate}
\end{lemma}

The proof has four steps.
A count of the sums of $d$ highest exponents gives (ii).
Distinct highest exponents with coefficient $1$ give linear independence over every ring.
Over $\Q$ the number of selected monomials is compared with the Hilbert function of the complete intersection defined by the quadratic parts of the equations; this shows that the selected monomials span.
The expansion of a monomial in the selected ones has integer coefficients, and so the statement passes from $\Q$ to $\Z$ and to every ring.

\begin{proof}
Step 1 (the exponents of degree $d$).
The highest exponents of the coordinates are the numbers $2\nu-1$ with $\nu$ in the set
\[
\mathcal V=\{0,1,2,4,\dots,2^{a-2}\},
\]
where $\nu=0$ belongs to $z$, $\nu=1$ to $x$ and $\nu=2^{j-1}$ to $w_j$.
Put $N=2^{a-2}$, the largest element of $\mathcal V$.
The highest exponent of a monomial of degree $d$ is $2S-d$, where $S$ is the sum of the $d$ elements of $\mathcal V$ that belong to its factors.
Let $A_d$ be the set of the sums of $d$ elements of $\mathcal V$, repetitions being allowed.
For an integer $r\ge0$ let $\nu_2(r)$ be the number of digits $1$ in its binary expansion.
We claim that
\begin{equation}\label{eq:PB2:Ad}
A_d=\{\,qN+r:\ q\ge0,\ 0\le r<N,\ q+\nu_2(r)\le d\,\}.
\end{equation}
Let $S=qN+r$ be as on the right.
The binary expansion writes $r$ as a sum of $\nu_2(r)$ distinct powers of two that are smaller than $N$; these are elements of $\mathcal V$.
Adding $q$ times the element $N$ and $d-q-\nu_2(r)$ times the element $0$ we obtain $S$ as a sum of $d$ elements of $\mathcal V$.
Conversely, let $S$ be a sum of $d$ elements of $\mathcal V$.
As long as some power of two smaller than $N$ occurs at least twice among the summands, replace two of its occurrences by one occurrence of its double, which is an element of $\mathcal V$, and by one summand $0$.
The sum and the number of summands do not change, and the number of nonzero summands decreases, so the process stops.
At the end each power of two smaller than $N$ occurs at most once.
Let $q$ be the number of summands equal to $N$ and $r$ the sum of the summands that are powers of two smaller than $N$.
Then $r<N$, the number of these summands is $\nu_2(r)$, and $q+\nu_2(r)\le d$.
This proves \eqref{eq:PB2:Ad}.

The integers $r$ with $0\le r<N$ and $\nu_2(r)=j$ are $\binom{a-2}{j}$ in number, and for each of them $q$ takes the values $0,\dots,d-j$ when $j\le d$.
Hence
\begin{equation}\label{eq:PB2:cardAd}
\lvert A_d\rvert=\sum_{j\ge0}\binom{a-2}{j}\max(d-j+1,\,0).
\end{equation}

\smallskip\noindent
Step 2 (the new exponents; proof of (ii)).
The exponents $2S-d$ with $S\in A_d$ are pairwise distinct and have the parity of $d$.
If $S\in A_{d-2}$ then $S+1\in A_d$, because $1$ and $0$ are elements of $\mathcal V$, and $2(S+1)-d=2S-(d-2)$.
So every highest exponent that occurs in degree $d-2$ occurs in degree $d$.
By induction, the highest exponents with the parity of $d$ that occur in degrees smaller than $d$ are those of degree $d-2$.
The number of selected monomials of degree $d$ is the number of highest exponents that occur in degree $d$ and in no smaller degree.
It is therefore $\lvert A_d\rvert-\lvert A_{d-2}\rvert$, where $A_{-1}$ and $A_{-2}$ are empty.
In \eqref{eq:PB2:cardAd} the difference $\max(d-j+1,0)-\max(d-j-1,0)$ is $2$ for $j\le d-1$, is $1$ for $j=d$ and is $0$ for $j>d$.
So
\[
\lvert A_d\rvert-\lvert A_{d-2}\rvert
=\sum_{j\le d}\binom{a-2}{j}+\sum_{j\le d-1}\binom{a-2}{j}
=\sum_{j\le d}\Bigl(\binom{a-2}{j}+\binom{a-2}{j-1}\Bigr)
=\sum_{j\le d}\binom{a-1}{j},
\]
which is $H_a(d)$, since the terms with $j>a-1$ vanish.
The values for $d\le3$ follow: $H_a(1)=a$, then $H_a(2)=a+\binom{a-1}{2}=\binom{a+1}{2}-(a-1)$, and $H_a(3)=H_a(2)+\binom{a-1}{3}=\binom{a+2}{3}-a(a-1)$.

\smallskip\noindent
Step 3 (independence).
The selected monomials have pairwise distinct highest exponents, and their terms of highest exponent have the coefficient $1$.
In a linear combination of selected monomials with coefficients in $R$, not all zero, consider the largest of the highest exponents of the monomials that have a nonzero coefficient.
The coefficient of this power of $s$ in the combination is the coefficient of the corresponding monomial.
So the combination is not zero.

\smallskip\noindent
Step 4 (the selected monomials span).
Let first $R=\Q$.
The quadratic parts of the equations \eqref{eq:PB2:chain} are
\begin{equation}\label{eq:PB2:leading}
Q_0=xz,\qquad Q_{j-1}=w_jz-w_{\pi(j)}^2\quad(2\le j\le a-1).
\end{equation}
Let $\mathcal R$ be the quotient of the polynomial ring $\Q[x,z,w_2,\dots,w_{a-1}]$ by the ideal generated by these $a-1$ forms.
Their common zeros, over an algebraic closure of $\Q$, form two lines.
Indeed, if $z\ne0$ then $x=0$ by the first form, and the others give $w_2=0$, $w_3=0$, and so on: this is the axis of $z$.
If $z=0$ the forms $Q_1,\dots,Q_{a-2}$ give $x=0$ and $w_2=\dots=w_{a-2}=0$, while $w_{a-1}$ is arbitrary: this is the axis of $w_{a-1}$, or the axis of $x$ if $a=2$.
So the ideal has height $a-1$.
In a polynomial ring over a field, $a-1$ forms that generate an ideal of height $a-1$ form a regular sequence, because the ring is Cohen--Macaulay \cite{Stacks}.
The Hilbert series of $\mathcal R$ is therefore
\[
\frac{(1-q^2)^{a-1}}{(1-q)^a}=\frac{(1+q)^{a-1}}{1-q},
\]
and the dimension of its part of degree $d$ is $\sum_{j\le d}\binom{a-1}{j}=H_a(d)$.

Restriction to the chain maps the forms of degree $d$ onto $\mathcal F_d/\mathcal F_{d-1}$.
It maps the product of $Q_l$ and a form of degree $d-2$ into $\mathcal F_{d-1}$: on the chain $Q_l$ is equal to a polynomial of degree at most one, by \eqref{eq:PB2:chain}.
So $\mathcal F_d/\mathcal F_{d-1}$ is a quotient of the part of degree $d$ of $\mathcal R$, and its dimension is at most $H_a(d)$.
Consequently $\dim\mathcal F_d\le\sum_{d'\le d}H_a(d')$, which by (ii) is the number of selected monomials of degree at most $d$.
These are linearly independent elements of $\mathcal F_d$ by Step 3, so they form a basis of $\mathcal F_d$ over $\Q$.

Let now $m$ be any monomial of degree $d$, and write $m=\sum_ic_im_i$ with rational $c_i$, where $m_1,m_2,\dots$ are the selected monomials of degree at most $d$, ordered so that their highest exponents $E_1>E_2>\cdots$ decrease.
The monomials $m_{i'}$ with $i'>i$ contain no term in $s^{E_i}$, and $m_i$ contains it with the coefficient $1$.
So $c_i$ is the coefficient of $s^{E_i}$ in the Laurent polynomial $m-\sum_{i'<i}c_{i'}m_{i'}$.
By induction on $i$ this Laurent polynomial has integer coefficients, and $c_i$ is an integer.
The identity $m=\sum_ic_im_i$ thus holds in $\Z[s,s^{-1}]$, and hence in $R[s,s^{-1}]$ for every ring $R$.
So the selected monomials of degree at most $d$ span $\mathcal F_d$ over $R$.
With Step 3 this proves (i).
\end{proof}

The selected monomials of degree at most three of a chain are called its local functions, each with its degree.
The local functions of a block of type $1$ are $1,v,v^2,v^3$, of degrees $0,1,2,3$, and those of a block of type $0$ are $1$ and $y$, of degrees $0$ and $1$.
We fix the order of \cref{app:PB2:chain} once and for all: within a degree the monomials are ordered lexicographically for the order $x,z,w_2,\dots,w_{a-1}$ of the coordinates.
For the chains of length two and three the local functions are then those of \cref{sec:app:PB1},
\[
1;\ x,\ z;\ x^2,\ z^2;\ x^3,\ z^3\qquad\text{and}\qquad 1;\ x,\ z,\ w;\ x^2,\ xw,\ z^2,\ w^2;\ x^2w,\ xw^2,\ z^3,\ w^3 ,
\]
where the semicolons separate the degrees.
For the chains of length four and five the local functions of positive degree are
\begin{equation}\label{eq:PB2:local45}
\begin{aligned}
a=4:\quad& x,\ z,\ w_2,\ w_3;\quad x^2,\ xw_2,\ xw_3,\ z^2,\ zw_3,\ w_2w_3,\ w_3^2;\\
& x^2w_2,\ x^2w_3,\ xw_2w_3,\ xw_3^2,\ z^3,\ zw_3^2,\ w_2w_3^2,\ w_3^3,\\[3pt]
a=5:\quad& x,\ z,\ w_2,\ w_3,\ w_4;\quad x^2,\ xw_2,\ xw_3,\ xw_4,\ z^2,\ zw_3,\ zw_4,\ w_2w_3,\ w_2w_4,\ w_3w_4,\ w_4^2;\\
& x^2w_2,\ x^2w_3,\ x^2w_4,\ xw_2w_3,\ xw_2w_4,\ xw_3w_4,\ xw_4^2,\ z^3,\ z^2w_4,\ zw_3w_4,\ zw_4^2,\\
& w_2w_3w_4,\ w_2w_4^2,\ w_3w_4^2,\ w_4^3 .
\end{aligned}
\end{equation}
Their numbers in the degrees $1,2,3$ are $4,7,8$ and $5,11,15$, in accordance with \cref{app:PB2:chain}.
For a chain of length $a$ there are $H_a(1)+H_a(2)+H_a(3)$ local functions of positive degree; this number is $6$, $11$, $19$, $31$ for $a=2,3,4,5$.

The second property concerns the quadratic parts \eqref{eq:PB2:leading}.

\begin{lemma}\label{app:PB2:syz}
Let the coordinates of a chain of length $a$ be among the variables $x_1,\dots,x_e$, and let $Q_0,\dots,Q_{a-2}$ be the quadratic parts \eqref{eq:PB2:leading} of its equations.
If $A_0,\dots,A_{a-2}$ are linear forms in $x_1,\dots,x_e$ over a field such that
\[
A_0Q_0+A_1Q_1+\dots+A_{a-2}Q_{a-2}=0,
\]
then all the $A_l$ are zero.
The same holds for one block of type $0$ and its quadratic part $y^2$.
\end{lemma}

\begin{proof}
For a block of type $0$ the statement is clear.
Consider a chain, and set $z=0$ in the relation.
The form $Q_0$ becomes $0$ and $Q_{j-1}$ becomes $-w_{\pi(j)}^2$, so that
\[
\sum_{j=2}^{a-1}\bar A_{j-1}\,w_{\pi(j)}^2=0,
\]
where $\bar A_l$ is $A_l$ with $z$ set to zero.
The squares $w_{\pi(j)}^2$ are the squares of the distinct variables $x,w_2,\dots,w_{a-2}$.
A monomial of degree three is divisible by the square of at most one variable.
So the monomials of the products $\bar A_{j-1}w_{\pi(j)}^2$ for different $j$ are different, and each $\bar A_{j-1}$ is zero.
Hence $A_l=c_lz$ with a constant $c_l$, for $1\le l\le a-2$.
Dividing the relation by $z$ we get
\[
A_0\,x+\sum_{j=2}^{a-1}c_{j-1}\bigl(w_jz-w_{\pi(j)}^2\bigr)=0 .
\]
Set $x=0$.
The monomials $w_jz$ with $2\le j\le a-1$ are distinct, they are not squares, and they do not contain $x$.
So all the $c_{j-1}$ are zero, then $A_0\,x=0$, and $A_0=0$.
\end{proof}

We now take products.
Let a list of blocks be given, each of type $0$, of type $1$, or a chain, on pairwise disjoint sets of coordinates which together are the variables $x_1,\dots,x_e$.
Let $c$ be the total number of their equations.
The number of free coordinates is $e-c$; it is the number of blocks that are not of type $0$.
For a field $F$ the product $X\subseteq F^e$ of the blocks is the set of common zeros of the $c$ equations.
A point of $X$ is given by its parameters, one in $F$ for each block of type $1$ and one in $F^\times$ for each chain, and by a choice of $0$ or $1$ for each block of type $0$.
As in \cref{sec:app:PB1}, $J_d(X)$ denotes the space of the functions on $X$ that are restrictions of polynomials of degree at most $d$.
A product of local functions, one from each block, is a monomial in $x_1,\dots,x_e$; its degree is the sum of the degrees of its factors.
We call the products of local functions of degree at most three the selected monomials of the product of blocks.
The monomials of degree two and of degree three that are not selected will serve as pivots.

\begin{lemma}\label{app:PB2:product}
Let $X$ be a product of blocks as above, over an infinite field $F$, and let $Q'_1,\dots,Q'_c$ be the quadratic parts of its $c$ equations.
\begin{enumerate}[label=(\roman*)]
\item The forms $Q'_1,\dots,Q'_c$ are linearly independent, and the $ce$ cubic forms $x_iQ'_a$ are linearly independent.
\item For $d\le3$ the selected monomials of degree at most $d$ restrict to a basis of $J_d(X)$.
There are $n_2$ selected monomials of degree at most two and $n_3$ selected monomials of degree at most three, so that $\dim J_2(X)=n_2$ and $\dim J_3(X)=n_3$.
Every monomial of degree at most one is selected.
\item There are $c$ monomials of degree two that are not selected, and the matrix of the coefficients of $Q'_1,\dots,Q'_c$ at these monomials is invertible.
There are $ce$ monomials of degree three that are not selected, and the matrix of the coefficients of the forms $x_iQ'_a$ at these monomials is invertible.
\item At every point of $X$ the square matrix of the partial derivatives of the $c$ equations with respect to the $c$ dependent coordinates is invertible.
\end{enumerate}
\end{lemma}

\begin{proof}
(i) Grade the polynomial ring by the blocks, the degree of a monomial being the vector of its degrees in the coordinates of the several blocks.
Each $Q'_a$ is homogeneous for this grading, of degree two in its own block.
A product $x_iQ'_a$ has degree at least two in the block of $Q'_a$ and degree at most one in every other block.
So in a linear relation among the forms $x_iQ'_a$ the terms that belong to the equations of one block form a relation by themselves.
Such a relation reads $\sum_lA_lQ_l=0$, where the $Q_l$ are the quadratic parts of that block and the $A_l$ are linear forms in $x_1,\dots,x_e$, and by \cref{app:PB2:syz} the $A_l$ are zero.
The same reasoning with constants in place of the linear forms shows that the $Q'_a$ are linearly independent.

(ii) In each block the local functions are linearly independent as functions on the block.
For type $0$ these are the functions $1$ and $y$ on two points.
For type $1$ they are powers of $v$ on the infinite set $F$.
For a chain they are linearly independent Laurent polynomials by \cref{app:PB2:chain}, and a nonzero Laurent polynomial has a nonzero value on the infinite set $F^\times$.
Products of linearly independent functions of separate variables are linearly independent, so the selected monomials are linearly independent on $X$.
They span $J_d(X)$: a monomial of degree at most $d$ is a product of monomials of the blocks, and on a block every monomial of degree $d'$ is a combination of local functions of degree at most $d'$.
For a chain this is \cref{app:PB2:chain}, for type $0$ it holds because $y^k=y$ on the two points for $k\ge1$, and for type $1$ there is nothing to show.

It remains to count.
The numbers of local functions of degree $d\le3$ are the coefficients of $q^d$ in the power series
\[
1+q,\qquad\frac1{1-q},\qquad\frac{(1+q)^{a-1}}{1-q}
\]
for a block of type $0$, a block of type $1$ and a chain of length $a$; for the chain this is the formula for $H_a(d)$.
The product of these series over all the blocks is $(1+q)^c(1-q)^{-(e-c)}=(1-q^2)^c(1-q)^{-e}$, since $c$ is the number of blocks of type $0$ plus the sum of the numbers $a-1$, and $e-c$ is the number of the other blocks.
So the number of selected monomials of degree at most $d$ is, for $d\le3$, the coefficient of $q^d$ in $(1-q^2)^c(1-q)^{-e-1}$, which is $\binom{e+d}{d}-c\binom{e+d-2}{d-2}$.
For $d=2$ this is $n_2$ and for $d=3$ it is $n_3$.
The local functions of degree one of a block are all its coordinates, which gives the last assertion.

(iii) The number of monomials of degree two that are not selected is $D_e-(n_2-1-e)=c$, and the number of monomials of degree three that are not selected is $C_e-(n_3-n_2)=ce$.
Let $f_1,\dots,f_c$ be the equations, written as polynomials that vanish on $X$, so that $f_a-Q'_a$ has degree at most one.
Suppose that a combination $Q=\sum_a\lambda_aQ'_a$ has the coefficient zero at every monomial of degree two that is not selected.
On $X$ the form $Q$ is equal to $-\sum_a\lambda_a(f_a-Q'_a)$, a polynomial of degree at most one.
So a combination of selected monomials of degree two is equal, on $X$, to a combination of selected monomials of degree at most one.
By (ii) the form $Q$ is zero, and by (i) all $\lambda_a$ are zero.
Hence the square matrix of the first assertion has trivial kernel.
The second assertion is proved in the same way.
If a combination $Q=\sum_{i,a}\lambda_{i,a}x_iQ'_a$ has the coefficient zero at every monomial of degree three that is not selected, then it is a combination of selected monomials of degree three, and on $X$ it is equal to the polynomial $-\sum_{i,a}\lambda_{i,a}x_i(f_a-Q'_a)$ of degree at most two.
By (ii) it is zero, and by (i) all $\lambda_{i,a}$ are zero.

(iv) The matrix is formed of the matrices of the blocks along the diagonal, and these are invertible by \cref{app:PB2:block}.
\end{proof}

\subsubsection{Witnesses and the rate of the graded laws}\label{sec:app:PB2:witness}

In \cref{sec:app:PB1} the graded laws were reached from points on a fixed variety at which the functions of degree at most three are separated by their values and first derivatives.
The condition that we now formulate is weaker, and it is the one that the proof uses.
It concerns the moments $\sum_j\omega_jm(\xi_j)$ of weighted points $\xi_j$ on $c$ quadrics, for monomials $m$ of degree at most three.
The moments are functions of the weights, of the points and of the quadrics, and the condition is that their differential has full rank at one place where the moments of degree at most two vanish.
The quadrics are allowed to move in the directions that keep their homogeneous parts of degree two.

Let $F$ be a field, let $f_1,\dots,f_c\in F[x_1,\dots,x_e]$ be polynomials of degree at most two, and let $I\subseteq\{1,\dots,e\}$ be a set of $e-c$ indices.
As in \cref{sec:app:PB1} the coordinates $x_i$ with $i\in I$ are called free and the others dependent, and $I'$ is the complement of $I$.
Let $\xi\in F^e$ be a common zero of the $f_a$ at which the square matrix
\[
\mathcal J(\xi)=\Bigl(\frac{\partial f_a}{\partial x_i}(\xi)\Bigr)_{1\le a\le c,\ i\in I'}
\]
is invertible.
For a polynomial $g$ and a vector $u\in F^e$ we write $\partial_ug(\xi)=\sum_ku_k\,(\partial g/\partial x_k)(\xi)$.
For each $i\in I$ there is exactly one vector $\mathbf t_i(\xi)\in F^e$ whose free coordinates are $1$ at the index $i$ and $0$ at the other indices of $I$ and which satisfies $\partial_{\mathbf t_i(\xi)}f_a(\xi)=0$ for all $a$.
For each $a$ with $1\le a\le c$ there is exactly one vector $\mathbf n_a(\xi)\in F^e$ whose free coordinates all vanish and which satisfies
\[
\partial_{\mathbf n_a(\xi)}f_b(\xi)=-\delta_{ab}\qquad(1\le b\le c).
\]
The vectors $\mathbf t_i(\xi)$ span the tangent space at $\xi$ of the variety $f_1=\dots=f_c=0$.
The vector $\mathbf n_a(\xi)$ is the velocity of the point when the constant term of $f_a$ increases and the free coordinates of the point are kept; if instead the coefficient of a monomial $u$ of degree at most one increases, the velocity is $u(\xi)\,\mathbf n_a(\xi)$.

\begin{definition}\label{app:PB2:witness}
Let $F$ be a field.
A witness for $(e,c)$ over $F$ consists of polynomials $f_1,\dots,f_c\in F[x_1,\dots,x_e]$ of degree at most two with homogeneous parts $Q'_1,\dots,Q'_c$ of degree two, of a chart $\sigma_0=(\mathcal P_0,\mathcal C_0)$, of a set $I$ of $e-c$ free indices, and of points $\xi_1,\dots,\xi_n\in F^e$, with the following properties.
\begin{enumerate}[label=(\alph*)]
\item The matrix of the coefficients of $Q'_1,\dots,Q'_c$ at the monomials of $\mathcal P_0$ is invertible, and so is the matrix of the coefficients of the $ce$ forms $x_iQ'_a$ at the monomials of $\mathcal C_0$.
\item Each $\xi_j$ is a common zero of $f_1,\dots,f_c$, and the matrix $\mathcal J(\xi_j)$ is invertible.
\item Put $\mathcal B_2=M_{\le2}\setminus\mathcal P_0$, a set of $n_2$ monomials.
The square matrix $(m(\xi_j))$ with $m\in\mathcal B_2$ and $1\le j\le n_2$ is invertible.
\item Put $\mathcal B_3=\mathcal B_2\cup(M_3\setminus\mathcal C_0)$, a set of $n_3$ monomials, and let $\omega_1,\dots,\omega_n\in F$ be the weights determined by
\begin{equation}\label{eq:PB2:wweights}
\omega_n=1,\qquad\sum_{j=1}^n\omega_j\,m(\xi_j)=0\quad(m\in\mathcal B_2).
\end{equation}
The matrix whose rows are indexed by the monomials $m\in\mathcal B_3$ and which has the following three groups of columns has rank $n_3$:
\begin{align}
&m(\xi_j)&&(1\le j\le n),\label{eq:PB2:colV}\\
&\omega_j\,\partial_{\mathbf t_i(\xi_j)}m(\xi_j)&&(1\le j\le n,\ i\in I),\label{eq:PB2:colT}\\
&\sum_{j=1}^n\omega_j\,u(\xi_j)\,\partial_{\mathbf n_a(\xi_j)}m(\xi_j)&&(1\le a\le c,\ u\in M_{\le1}).\label{eq:PB2:colA}
\end{align}
\end{enumerate}
We call this matrix the joint differential of the witness.
It has $n_3$ rows and $n(1+e-c)+c(e+1)$ columns.
\end{definition}

By (c) the weights in (d) exist and are unique.
The first group of columns of the joint differential contains the derivatives of the moments $\sum_j\omega_jm(\xi_j)$ with respect to the weights.
The second contains their derivatives with respect to the free coordinates of the points, the quadrics being fixed.
The third contains their derivatives with respect to the coefficients of the terms of degree at most one of the quadrics, the free coordinates of the points being fixed.
A coefficient of $f_a$ is shared by all the points, which is why the columns of the third group are sums over $j$.
Suppose that the points $\xi_1,\dots,\xi_{n_2}$ separate the functions of degree at most three on the variety to first order, in the sense of \cref{sec:app:PB1}, and that the weights $\omega_1,\dots,\omega_{n_2}$ are not zero.
Then the first two groups of columns alone have rank $n_3$; this is shown in \cref{app:PB2:septowitness}.
The third group is what is new here.
A witness over $F$ is also a witness over every field that contains $F$.
When $c=e$ there are no free indices, and the second group of columns is empty.

On a product of blocks most of the conditions hold by themselves.

\begin{lemma}\label{app:PB2:graphwitness}
Let $X\subseteq F^e$ be a product of blocks as in \cref{app:PB2:product}, over an infinite field $F$, with equations $f_1,\dots,f_c$.
Let $\mathcal P_0$ be the set of the monomials of degree two that are not selected and $\mathcal C_0$ the set of the monomials of degree three that are not selected, and let $I$ be the set of the indices of the free coordinates of the blocks.
\begin{enumerate}[label=(\roman*)]
\item Conditions (a) and (b) of \cref{app:PB2:witness} hold for every choice of points $\xi_1,\dots,\xi_n$ of $X$.
The sets $\mathcal B_2$ and $\mathcal B_3$ are the sets of the selected monomials of degree at most two and at most three.
\item Let $\xi\in X$.
If $x_i$ is the free coordinate of a block, then $\mathbf t_i(\xi)$ is zero outside this block; on a block of type $1$ it is the unit vector, and on a chain it is the derivative of the parametrization \eqref{eq:PB2:param} with respect to $s$.
If $f_a$ is an equation of a block, then $\mathbf n_a(\xi)$ is zero outside this block.
For a block of type $0$ with coordinate $y$ its coordinate is $1-2y$, that is, $1$ at $y=0$ and $-1$ at $y=1$.
\end{enumerate}
So points $\xi_1,\dots,\xi_n$ of $X$ form a witness, with these choices, as soon as they satisfy (c) and (d).
\end{lemma}

\begin{proof}
(i) Condition (a) is \cref{app:PB2:product}(iii) and condition (b) is \cref{app:PB2:product}(iv).
The sets $\mathcal B_2$ and $\mathcal B_3$ are the complements of the pivots among the monomials of degree at most two and at most three.

(ii) An equation of a block contains only the coordinates of that block, so the conditions that define $\mathbf t_i(\xi)$ and $\mathbf n_a(\xi)$ can be solved inside the block of $x_i$, respectively of $f_a$, with zero coordinates elsewhere, and the solution is unique.
On a chain the equations vanish identically along the parametrization, so the derivative of the parametrization with respect to $s$ is annihilated by the differentials of the equations, and its coordinate $x$ is $1$.
For a block of type $0$ the condition is $(2y-1)\,\mathbf n_a(\xi)_y=-1$, and $(2y-1)^2=1$ at $y=0$ and at $y=1$.
\end{proof}

The main result of this paragraph is the following extension of the descent from a configuration of points in \cref{sec:app:PB1}.

\begin{proposition}\label{app:PB2:gradedrate}
Let $1\le c\le e$.
Suppose that there is a witness for $(e,c)$ over an algebraic closure of each prime field, that is, of $\Q$ and of $\F_p$ for every prime $p$.
Let $\sigma$ be a chart.
\begin{enumerate}[label=(\roman*)]
\item The universal graded law $G_\sigma$ has multiplication rate at most $n$ over $U_\sigma$.
Consequently every graded law of the chart $\sigma$ over a nonzero commutative ring has optimal multiplication rate.
\item Over an algebraically closed field every graded law of the chart $\sigma$ is smoothable.
\end{enumerate}
The chart $\sigma$, the charts of the witnesses and their sets of free indices need not be related, and the witnesses in different characteristics may be of different kinds.
\end{proposition}

The proof follows the one in \cref{sec:app:PB1}.
A ring $P_\sigma$ contains the coefficients of $c$ quadrics, the coordinates of $n$ points on them and one weight.
Over it the algebra of functions on the $n$ points degenerates to a graded law of the chart, which gives a homomorphism $U_\sigma\to P_\sigma$ and the rate over $P_\sigma$.
The first two steps below recall this construction; nothing in them is new.
The work is in the third step, which shows at a witness that the differential of the parameters of the graded law is onto, and it is there that the three groups of columns of the joint differential enter.
The remaining steps pass from the chart of the witness to an arbitrary chart, prove that $U_\sigma\to P_\sigma$ is pure, and deduce smoothability.

\begin{proof}
We assume that $U_\sigma$ is not the zero ring; otherwise there is nothing to prove.

\smallskip\noindent
Step 1 (the ring of quadrics, points and a weight).
Let $I$ be a set of $e-c$ indices, with complement $I'$.
Let $R^0_I$ be the polynomial ring over $\Z$ in the following indeterminates: coefficients $\alpha_{a,m}$ for $1\le a\le c$ and $m\in M_{\le2}$, free coordinates $\xi_{j,i}$ for $1\le j\le n$ and $i\in I$, and a weight $\omega$.
Let $R^1_I$ be the polynomial ring over $R^0_I$ in dependent coordinates $\xi_{j,i}$ for $1\le j\le n$ and $i\in I'$.
Put
\[
f_a=\sum_{m\in M_{\le2}}\alpha_{a,m}\,m,\qquad\xi_j=(\xi_{j,1},\dots,\xi_{j,e}),\qquad
\mathcal J_j=\det\Bigl(\frac{\partial f_a}{\partial x_i}(\xi_j)\Bigr)_{1\le a\le c,\ i\in I'},
\]
and
\[
P^\natural_I=R^1_I\big/\bigl(f_a(\xi_j):\ 1\le a\le c,\ 1\le j\le n\bigr)\ \bigl[(\mathcal J_1\cdots\mathcal J_n)^{-1}\bigr].
\]
This ring is presented over $R^0_I$ by $cn$ equations in $cn$ variables, and the determinant of the matrix of the partial derivatives of the equations with respect to these variables is $\mathcal J_1\cdots\mathcal J_n$, which is invertible.
By the Jacobian criterion $P^\natural_I$ is \'etale over $R^0_I$ \cite[Section 10.137]{Stacks}.
So it is flat over $R^0_I$ and over $\Z$, and $P^\natural_I$ and its localizations are torsion-free abelian groups.

Let $\pi_\sigma$ be the determinant of the matrix $(\alpha_{a,p_b})_{1\le a,b\le c}$ of the coefficients of the $f_a$ at the quadratic pivots of $\sigma=(\mathcal P,\mathcal C)$.
Where $\pi_\sigma$ is invertible, multiplying $(f_1,\dots,f_c)$ by the inverse of this matrix gives polynomials
\[
\tilde f_a=Q_a+\ell_a,\qquad Q_a=p_a+\sum_{m\in M_2\setminus\mathcal P}q_{a,m}\,m,\qquad\deg\ell_a\le1,
\]
which vanish at the points $\xi_j$; this defines elements $q_{a,m}$.
Let $\mathcal B_2(\sigma)=M_{\le2}\setminus\mathcal P$, let $E_\sigma$ be the square matrix $(m(\xi_j))$ with $m\in\mathcal B_2(\sigma)$ and $1\le j\le n_2$, and put
\[
P_{\sigma,I}=P^\natural_I\bigl[(\omega\,\pi_\sigma\,\det E_\sigma\,\Delta_\sigma(q))^{-1}\bigr].
\]
Over $P_{\sigma,I}$ let $\omega_n=\omega$ and let $\omega_1,\dots,\omega_{n_2}$ be the solution of the linear system $\sum_{j\le n_2}\omega_jm(\xi_j)=-\omega\,m(\xi_n)$, $m\in\mathcal B_2(\sigma)$, whose matrix is the transpose of $E_\sigma$.
Then
\begin{equation}\label{eq:PB2:moments}
\sum_{j=1}^n\omega_j\,g(\xi_j)=0\qquad\text{for every polynomial $g$ of degree at most two with coefficients in $P_{\sigma,I}$.}
\end{equation}
For $g\in\mathcal B_2(\sigma)$ this is the definition of the weights, and for a pivot $p_a$ the equations $\tilde f_a(\xi_j)=0$ express $p_a(\xi_j)$ as a combination of the $m(\xi_j)$ with $m\in\mathcal B_2(\sigma)$ whose coefficients do not depend on $j$.
The moments of order three define the linear form
\[
\Phi\colon S_3(P_{\sigma,I})\to P_{\sigma,I},\qquad\Phi(g)=\sum_{j=1}^n\omega_j\,g(\xi_j).
\]
It vanishes on the forms $x_iQ_a$, because $x_iQ_a=x_i\tilde f_a-x_i\ell_a$, where the first term vanishes at all the points and the second has degree at most two.
We obtain a homomorphism
\[
\kappa_{\sigma,I}\colon U_\sigma\to P_{\sigma,I},\qquad q_{a,m}\mapsto q_{a,m},\qquad\varphi_m\mapsto\Phi(m)\quad(m\in M_3\setminus\mathcal C),
\]
and by the uniqueness in \eqref{eq:PB2:Phi} the law $G_\sigma\otimes_{U_\sigma}P_{\sigma,I}$ is the graded law over $P_{\sigma,I}$ whose linear form is the moment form $\Phi$.

\smallskip\noindent
Step 2 (the degeneration).
Write $P=P_{\sigma,I}$.
In the split algebra $P^n$ of functions on the $n$ labels let $\operatorname{ev}(g)=(g(\xi_1),\dots,g(\xi_n))$ be the vector of values of a polynomial $g$, let $\varepsilon$ be the vector whose last coordinate is $\omega^{-1}$ and whose other coordinates are zero, and let $\omega(v)=\sum_j\omega_jv_j$ be the weight functional.
The $n$ vectors $\operatorname{ev}(m)$, $m\in\mathcal B_2(\sigma)$, and $\varepsilon$ form a basis of $P^n$: their matrix is block triangular, with the invertible matrix $E_\sigma$ in the first $n_2$ rows and columns and the entry $\omega^{-1}$ in the last place.
The weight functional vanishes on the first $n_2$ of them by \eqref{eq:PB2:moments}, and $\omega(\varepsilon)=1$.
So the coefficient of $\varepsilon$ in the expansion of a vector $v$ in this basis is $\omega(v)$.
In $P[t]^n$ put
\[
X_i=t\operatorname{ev}(x_i),\qquad Y_m=t^2\operatorname{ev}(m)\quad(m\in M_2\setminus\mathcal P),\qquad\Lambda=t^3\varepsilon .
\]
If $x_ix_j$ is not a pivot, then $X_iX_j=Y_{x_ix_j}$.
If $x_ix_j=p_a$, then $\operatorname{ev}(p_a)=-\sum_mq_{a,m}\operatorname{ev}(m)-\operatorname{ev}(\ell_a)$, hence
\[
X_iX_j=-\sum_{m\in M_2\setminus\mathcal P}q_{a,m}\,Y_m-t^2\operatorname{ev}(\ell_a),
\]
and $t^2\operatorname{ev}(\ell_a)$ is a combination of $t^2\cdot1$ and of the $tX_k$.
For $m\in M_2\setminus\mathcal P$ the expansion of $\operatorname{ev}(x_im)$ in the basis reads
\[
\operatorname{ev}(x_im)=b_0+\sum_kb_k\operatorname{ev}(x_k)+\sum_{m'\in M_2\setminus\mathcal P}b_{m'}\operatorname{ev}(m')+\Phi(x_im)\,\varepsilon ,
\]
so that
\[
X_iY_m=t^3b_0+t^2\sum_kb_kX_k+t\sum_{m'}b_{m'}Y_{m'}+\Phi(x_im)\,\Lambda .
\]
In the same way $Y_mY_{m'}=t^4\operatorname{ev}(mm')$ is a combination of $t^4$, of the $t^3X_k$, of the $t^2Y_{m''}$ and of $t\Lambda$.
Finally $\Lambda X_i=t\,x_i(\xi_n)\Lambda$, $\Lambda Y_m=t^2m(\xi_n)\Lambda$ and $\Lambda^2=t^3\omega^{-1}\Lambda$.
Consequently the $P[t]$-module $\mathcal A$ spanned by $1$, the $X_i$, the $Y_m$ and $\Lambda$ is a subalgebra of $P[t]^n$.
It is free on these $n$ elements, since they form a basis after $t$ is inverted, and then it is the split algebra $P[t,t^{-1}]^n$, whose multiplication tensors have rank $n$.
At $t=0$ the formulas become $X_iX_j=Y_{x_ix_j}$ or $-\sum_mq_{a,m}Y_m$ and $X_iY_m=\Phi(x_im)\Lambda$, all other products of the basis elements different from $1$ being zero.
This is the law $G_\sigma\otimes_{U_\sigma}P$ of \eqref{eq:PB2:gradedlaw}.
By the Laurent specialization lemma, \cref{src:14.9:lem1}, it has multiplication rate at most $n$ over $P=P_{\sigma,I}$.

\smallskip\noindent
Step 3 (the differential at a witness).
Let $F$ be an algebraically closed field over which there is a witness, with polynomials $f^0_a$, chart $\sigma_0=(\mathcal P_0,\mathcal C_0)$, free indices $I_0$, points $\xi^0_j$ and weights $\omega^0_j$.
The coefficients of the $f^0_a$, the coordinates of the points and the value $1$ for $\omega$ define a homomorphism $\theta\colon P_{\sigma_0,I_0}\to F$.
Indeed the equations $f_a(\xi_j)=0$ hold and the $\mathcal J_j$ are not zero at $\theta$ by (b), the elements $\pi_{\sigma_0}$ and $\Delta_{\sigma_0}(q)$ are not zero by (a), and $\det E_{\sigma_0}$ is not zero by (c).
The weights of Step 1 take the values $\omega^0_j$ at $\theta$, by \eqref{eq:PB2:wweights}.
We show that $\kappa_{\sigma_0,I_0}\otimes F\colon U_{\sigma_0}\otimes F\to P_{\sigma_0,I_0}\otimes F$ is injective.

Let $\mathbf s$ be a family of indeterminates, one for each generator of $R^0_{I_0}$: $s_{a,m}$ for $\alpha_{a,m}$, $s_{j,i}$ for $\xi_{j,i}$ with $i\in I_0$, and $s_\omega$ for $\omega$.
Map $R^0_{I_0}$ to the ring $F[[\mathbf s]]$ of formal power series by sending each generator to the sum of its value at $\theta$ and of its indeterminate.
For each $j$ the equations $f_a(\xi_j)=0$ have one and only one solution $\xi_{j,i}$, $i\in I_0'$, in $F[[\mathbf s]]$ with the constant terms $\xi^0_{j,i}$: the terms of each degree are determined by those of smaller degree through a linear system with the matrix $\mathcal J(\xi^0_j)$.
The elements that are inverted in $P_{\sigma_0,I_0}$ have nonzero constant terms.
So we obtain a homomorphism $\Theta\colon P_{\sigma_0,I_0}\to F[[\mathbf s]]$ with constant term $\theta$.
For an element $u$ of $P_{\sigma_0,I_0}$ let $du$ be the homogeneous part of degree one of $\Theta(u)$, a linear form in the indeterminates, and let $d'u$ be obtained from $du$ by setting equal to zero the indeterminates $s_{a,m}$ with $m\in M_2$.
The indeterminates $s_{a,u}$ with $u\in M_{\le1}$ are kept in $d'u$.

We claim that the linear forms
\begin{equation}\label{eq:PB2:forms}
dq_{a,m}\quad(1\le a\le c,\ m\in M_2\setminus\mathcal P_0),\qquad d\Phi(m)\quad(m\in M_3\setminus\mathcal C_0)
\end{equation}
are linearly independent.
The $q_{a,m}$ are the entries of the product of the inverse of the matrix $(\alpha_{a,p_b})$ with the matrix $(\alpha_{b,m})$.
So $dq_{a,m}$ involves only indeterminates $s_{b,m'}$ with $m'\in M_2$, and among those with $m'\notin\mathcal P_0$ it involves only the $s_{b,m}$, with the coefficients of the inverse matrix at $\theta$.
Thus the forms $dq_{a,m}$ are linearly independent, and they vanish when the $s_{b,m'}$ with $m'\in M_2$ are set to zero.
It remains to show that the forms $d'\Phi(m)$ with $m\in M_3\setminus\mathcal C_0$ are linearly independent.

Set the $s_{a,m}$ with $m\in M_2$ equal to zero, and let $D\xi_j\in(F\mathbf s)^e$ be the vector of the parts of degree one of the series $\Theta(\xi_{j,k})$, $1\le k\le e$.
Its free coordinates are the $s_{j,i}$.
The part of degree one of the equation $f_a(\xi_j)=0$ is
\[
\sum_{u\in M_{\le1}}s_{a,u}\,u(\xi^0_j)+\partial_{D\xi_j}f^0_a(\xi^0_j)=0 .
\]
By the definition of the vectors $\mathbf t_i$ and $\mathbf n_a$ for the polynomials $f^0_a$ this gives
\begin{equation}\label{eq:PB2:Dxi}
D\xi_j=\sum_{i\in I_0}s_{j,i}\,\mathbf t_i(\xi^0_j)+\sum_{a=1}^c\Bigl(\sum_{u\in M_{\le1}}s_{a,u}\,u(\xi^0_j)\Bigr)\mathbf n_a(\xi^0_j).
\end{equation}
For a polynomial $g\in F[x_1,\dots,x_e]$ the part of degree one of $\Theta(g(\xi_j))$ is $D_jg=\partial_{D\xi_j}g(\xi^0_j)$.
Put $\varpi_j=d'\omega_j$, so that $\varpi_n=s_\omega$.
The definition of $\Phi$ and the identity \eqref{eq:PB2:moments} give
\begin{equation}\label{eq:PB2:dphi}
d'\Phi(m)=\sum_{j=1}^n\bigl(\varpi_j\,m(\xi^0_j)+\omega^0_j\,D_jm\bigr)\ \ (m\in M_3),\qquad
0=\sum_{j=1}^n\bigl(\varpi_j\,m(\xi^0_j)+\omega^0_j\,D_jm\bigr)\ \ (m\in\mathcal B_2).
\end{equation}
Consider the linear map
\[
\mathcal L\colon F^n\times(F^{I_0})^n\times(F^{M_{\le1}})^c\to F^{\mathcal B_3},\qquad
\mathcal L(\varsigma,\tau,\gamma)_m=\sum_{j=1}^n\bigl(\varsigma_j\,m(\xi^0_j)+\omega^0_j\,\partial_{v_j}m(\xi^0_j)\bigr),
\]
where $v_j=\sum_{i}\tau_{j,i}\,\mathbf t_i(\xi^0_j)+\sum_a\bigl(\sum_u\gamma_{a,u}u(\xi^0_j)\bigr)\mathbf n_a(\xi^0_j)$.
Its matrix is the joint differential of the witness: the coordinates $\varsigma_j$ give the columns \eqref{eq:PB2:colV}, the $\tau_{j,i}$ give the columns \eqref{eq:PB2:colT}, and the $\gamma_{a,u}$ give the columns \eqref{eq:PB2:colA}.
By (d) the map $\mathcal L$ is onto.

Let $u\in F^{M_3\setminus\mathcal C_0}$ be given.
Choose $(\varsigma,\tau,\gamma)$ such that $\mathcal L(\varsigma,\tau,\gamma)$ has the components $u_m$ for $m\in M_3\setminus\mathcal C_0$ and the components zero for $m\in\mathcal B_2$.
Give the indeterminates the values $s_{j,i}=\tau_{j,i}$, $s_\omega=\varsigma_n$ and $s_{a,u}=\gamma_{a,u}$.
Then $D\xi_j$ takes the value $v_j$, by \eqref{eq:PB2:Dxi}.
By the second part of \eqref{eq:PB2:dphi} the resulting values of $\varpi_1,\dots,\varpi_{n_2}$ satisfy a linear system with the invertible matrix $(m(\xi^0_j))_{m\in\mathcal B_2,\,j\le n_2}$.
The numbers $\varsigma_1,\dots,\varsigma_{n_2}$ satisfy the same system, because the components of $\mathcal L(\varsigma,\tau,\gamma)$ in $\mathcal B_2$ are zero.
So $\varpi_j$ takes the value $\varsigma_j$ for every $j$, and by the first part of \eqref{eq:PB2:dphi} the form $d'\Phi(m)$ takes the value $u_m$ for $m\in M_3\setminus\mathcal C_0$.
Hence the forms $d'\Phi(m)$ define a surjective map onto $F^{M_3\setminus\mathcal C_0}$, they are linearly independent, and the claim on the forms \eqref{eq:PB2:forms} is proved.

The ring $U_{\sigma_0}\otimes F$ is the polynomial ring over $F$ in the $q_{a,m}$ and the $\varphi_m$, localized at $\Delta_{\sigma_0}(q)$.
Let $H$ be a nonzero polynomial in these variables.
Expand $H$ at the point given by the values of the variables at $\theta$, and let $H_d$ be its nonzero homogeneous component of lowest degree $d$ in this expansion.
The series $\Theta(\kappa_{\sigma_0,I_0}(H))$ has no terms of degree less than $d$, and its part of degree $d$ is $H_d$ evaluated at the linear forms \eqref{eq:PB2:forms}.
These forms are linearly independent, so they are part of a system of linear coordinates in the indeterminates, and $H_d$ evaluated at them is not zero.
Hence $\kappa_{\sigma_0,I_0}(H)\ne0$.
This argument is valid in every characteristic.

\smallskip\noindent
Step 4 (all charts).
We keep $F$, the witness and $I_0$, and we show that $U_\sigma\otimes F\to P_{\sigma,I_0}\otimes F$ is injective for the given chart $\sigma$.
Let $\mathfrak G$ be the set of the pairs $(K,\Phi)$ in which $K$ is a subspace of dimension $c$ of $S_2(F)$ whose products $xq$, with $x\in S_1(F)$ and $q\in K$, span a space of dimension $ce$, and $\Phi$ is a linear form on $S_3(F)$ that vanishes on these products.
The subspaces $K$ of this kind form an open subset of the Grassmannian of subspaces of dimension $c$ of $S_2(F)$, which is an irreducible variety, and over this open subset the linear forms $\Phi$ are the fibers of a vector bundle of rank $C_e-ce$.
So $\mathfrak G$ is an irreducible variety.
For a chart $\sigma'$ let $\mathfrak G_{\sigma'}$ be the set of the pairs $(K,\Phi)$ for which $K$ has a basis $Q_1,\dots,Q_c$ of the form required by the chart, with $\Delta_{\sigma'}(q)\ne0$.
It is an open subset of $\mathfrak G$.
By \eqref{eq:PB2:Phi} the parameters $q$ and $\varphi_m=\Phi(m)$ identify $\mathfrak G_{\sigma'}$ with the set of the homomorphisms $U_{\sigma'}\otimes F\to F$, and $U_{\sigma'}\otimes F$ is its ring of regular functions.
When $\mathfrak G_{\sigma'}$ is not empty it is dense in $\mathfrak G$.

For a chart $\sigma'$ and a homomorphism $\theta'\colon P_{\sigma',I_0}\otimes F\to F$, the quadratic parts at $\theta'$ of the polynomials $f_a$ span a subspace $K$, and the moment form $\Phi$ at $\theta'$ vanishes on the products $xq$ with $q\in K$.
The pair $(K,\Phi)$ belongs to $\mathfrak G_{\sigma'}$, and it corresponds to $\theta'\circ\kappa_{\sigma',I_0}$.
Let $\mathfrak D_{\sigma'}\subseteq\mathfrak G_{\sigma'}$ be the set of the pairs obtained in this way.

The set $\mathfrak D_{\sigma_0}$ is dense in $\mathfrak G_{\sigma_0}$.
Indeed, if a function $H\in U_{\sigma_0}\otimes F$ vanishes on $\mathfrak D_{\sigma_0}$, then $\kappa_{\sigma_0,I_0}(H)$ vanishes at all homomorphisms $P_{\sigma_0,I_0}\otimes F\to F$.
By the Nullstellensatz it is nilpotent, so a power of $H$ is in the kernel of $\kappa_{\sigma_0,I_0}\otimes F$, and $H=0$ by Step 3.
The set $\mathfrak G_{\sigma_0}$ is not empty, hence dense in $\mathfrak G$, and so $\mathfrak D_{\sigma_0}$ is dense in $\mathfrak G$.
Since $U_\sigma$ is not zero and is torsion-free, it is not zero after tensoring with $\Q$; if $U_\sigma\otimes F=0$ there is nothing to prove for this field.
Otherwise $\mathfrak G_\sigma$ is a nonempty open subset of $\mathfrak G$, and $\mathfrak D_{\sigma_0}\cap\mathfrak G_\sigma$ is dense in it.

We show that $\mathfrak D_{\sigma_0}\cap\mathfrak G_\sigma\subseteq\mathfrak D_\sigma$.
Let $\theta'$ be a homomorphism $P_{\sigma_0,I_0}\otimes F\to F$ whose pair $(K,\Phi)$ lies in $\mathfrak G_\sigma$.
Then $\pi_\sigma$ and $\Delta_\sigma(q)$ are not zero at $\theta'$.
The vectors of values at the first $n_2$ points of the monomials of $M_{\le2}\setminus\mathcal P$ span the same space as those of the monomials of $M_{\le2}\setminus\mathcal P_0$: both spaces are the space of the vectors of values of all polynomials of degree at most two, since the pivots of either chart can be eliminated by the equations.
This space is $F^{n_2}$, because $\det E_{\sigma_0}\ne0$ at $\theta'$.
Hence $\det E_\sigma\ne0$ at $\theta'$.
The rings $P_{\sigma_0,I_0}$ and $P_{\sigma,I_0}$ are localizations of the same ring $P^\natural_{I_0}$, so $\theta'$ is also defined on $P_{\sigma,I_0}\otimes F$.
The weights of the two charts agree at $\theta'$, since in both charts they are the solution of \eqref{eq:PB2:moments} with last weight $\omega$, and this solution is unique.
So the two charts attach the same pair $(K,\Phi)$ to $\theta'$, and this pair lies in $\mathfrak D_\sigma$.

Thus $\mathfrak D_\sigma$ is dense in $\mathfrak G_\sigma$.
An element of the kernel of $U_\sigma\otimes F\to P_{\sigma,I_0}\otimes F$ is a regular function on $\mathfrak G_\sigma$ that vanishes on $\mathfrak D_\sigma$, so it is zero.

\smallskip\noindent
Step 5 (purity and the proof of (i)).
Let $P_\sigma$ be the product of the rings $P_{\sigma,I}$ over all sets $I$ of $e-c$ indices, and let $\kappa_\sigma\colon U_\sigma\to P_\sigma$ have the components $\kappa_{\sigma,I}$.
The ring $P_\sigma$ is torsion-free by Step 1.
Let $p$ be a prime, let $F$ be an algebraic closure of $\F_p$, and let $I_0$ be the set of free indices of a witness over $F$.
The map $U_\sigma/pU_\sigma\to U_\sigma\otimes F$ is injective, and by Step 4 so is its composite with $U_\sigma\otimes F\to P_{\sigma,I_0}\otimes F$.
This composite factors through $P_\sigma/pP_\sigma$.
Hence $U_\sigma/pU_\sigma\to P_\sigma/pP_\sigma$ is injective.
In the same way, with an algebraic closure of $\Q$ and because $U_\sigma$ is torsion-free, $\kappa_\sigma$ is injective.
By \cref{src:14.8:lem1} the extension $U_\sigma\subseteq P_\sigma$ is pure as an inclusion of abelian groups.
By Step 2 the multiplication tensors of $G_\sigma\otimes_{U_\sigma}P_{\sigma,I}$ have asymptotic rank at most $n$ over each $P_{\sigma,I}$.
The asymptotic rank over a finite product of rings is the largest of the asymptotic ranks over the factors, because decompositions over the factors can be completed by zero terms to a common length and combined coordinate by coordinate.
So the bound holds over $P_\sigma$, and \cref{src:2.5} gives it for $G_\sigma$ over $U_\sigma$.
A graded law of the chart over a nonzero ring $B$ is a base change of $G_\sigma$, and base change does not increase the asymptotic rank.
The lower bound is \eqref{eq:src:4.1}.

\smallskip\noindent
Step 6 (smoothability).
Let $F$ be an algebraically closed field.
It contains an algebraic closure of its prime field, so there is a witness over $F$, and Steps 3 and 4 apply to $F$.
The structure constants of $G_\sigma$ in the basis $1$, $x_i$, $[m]$, $\ell$ are elements of $U_\sigma$.
So the graded laws of the chart over $F$ form the image of a morphism from $\mathfrak G_\sigma$ to the variety of laws of rank $n$, in the sense of \cref{sec:src:4.1}, and the pairs whose law is smoothable form a closed subset of $\mathfrak G_\sigma$.
This closed subset contains $\mathfrak D_\sigma$.
Indeed, for a homomorphism $\theta'\colon P_{\sigma,I_0}\otimes F\to F$ the algebra $\mathcal A\otimes_{P[t]}F[t]$ of Step 2 is a family of laws whose structure constants are polynomials in $t$.
Its member at $t=0$ is the graded law of the pair attached to $\theta'$, and its members at $t\ne0$ are isomorphic to $F^n$.
The values of $t$ at which the law is smoothable form a closed subset of the line that contains all $t\ne0$, hence also $t=0$.
Since $\mathfrak D_\sigma$ is dense in $\mathfrak G_\sigma$ by Step 4, every graded law of the chart over $F$ is smoothable.
\end{proof}

\subsubsection{From graded laws to the three conclusions}\label{sec:app:PB2:descent}

\Cref{app:PB2:gradedrate} concerns graded laws, whose top corrections vanish.
Two reductions remain.
A structural law with onto quadratic product and independent consequences becomes graded after a change of its generators, provided that a certain linear system can be solved; we solve it over a pure extension of the coefficient ring.
A normalized law has, over a pure extension, onto quadratic product and independent consequences.
Both reductions need laws of a special kind in every characteristic, at which some determinant is not zero.
For $c<e$ these special laws exist for every $e$; for $c=e$ we have them only for $e=5,6,7$, which are the cases needed.
At the end of the paragraph \cref{app:PB2:criterion} collects the results.

We call a quadratic form off-diagonal if it is a combination of the monomials $x_ix_j$ with $i\ne j$.
Let $F$ be a field.
The diagonal cubic is the linear form $\Phi_\Delta$ on $S_3(F)$ with $\Phi_\Delta(x_i^3)=1$ for all $i$ and $\Phi_\Delta(m)=0$ for every monomial $m$ of degree three that is not a cube.
If $q$ is an off-diagonal form and $x$ a variable, every monomial of $xq$ contains two distinct variables, so $\Phi_\Delta(xq)=0$.

\begin{lemma}\label{app:PB2:sharedcross}
Let $1\le c\le e-1$, and write the variables as $x_1$, $y_1,\dots,y_c$ and $v_1,\dots,v_{e-1-c}$.
Put $S=y_1+\dots+y_c$ and
\[
Q_a=y_a\,(x_1+S-y_a)=x_1y_a+\sum_{b\ne a}y_ay_b\qquad(1\le a\le c).
\]
These forms are off-diagonal, the matrix of their coefficients at the monomials $x_1y_1,\dots,x_1y_c$ is the identity, and the $ce$ cubic forms $x_iQ_a$ have a square minor of size $ce$, with integer entries, whose determinant is $\pm1$.
In particular the cubic forms $x_iQ_a$ are linearly independent over every field.
\end{lemma}

\begin{proof}
The first two assertions are clear.
For the minor we change some of the cubic forms by an operation of determinant $\pm1$.
For each pair $a<b$ we replace the form $y_aQ_b$ by
\[
y_bQ_a-y_aQ_b=y_ay_b^2-y_a^2y_b .
\]
The resulting $ce$ forms are listed in five groups, each with a monomial of degree three attached:
\[
\begin{array}{lll}
\text{(1)}\ x_1Q_a=x_1^2y_a+\sum_{b\ne a}x_1y_ay_b, & \text{monomial }x_1^2y_a, & 1\le a\le c;\\[2pt]
\text{(2)}\ v_jQ_a=x_1y_av_j+\sum_{b\ne a}y_ay_bv_j, & \text{monomial }x_1y_av_j, & 1\le a\le c,\ j\le e-1-c;\\[2pt]
\text{(3)}\ y_aQ_a=x_1y_a^2+\sum_{b\ne a}y_a^2y_b, & \text{monomial }x_1y_a^2, & 1\le a\le c;\\[2pt]
\text{(4)}\ y_bQ_a=x_1y_ay_b+y_ay_b^2+\sum_{d\ne a,b}y_ay_by_d, & \text{monomial }x_1y_ay_b, & a<b;\\[2pt]
\text{(5)}\ y_ay_b^2-y_a^2y_b, & \text{monomial }y_a^2y_b, & a<b.
\end{array}
\]
There are $c+c(e-1-c)+c+2\binom c2=ce$ forms and as many distinct monomials.
Consider the square matrix of the coefficients of the forms at these monomials, with rows indexed by the monomials and columns by the forms, both in the order of the groups.
The monomial $x_1^2y_a$ occurs only in the form $x_1Q_a$, the monomial $x_1y_av_j$ only in $v_jQ_a$, and $x_1y_a^2$ only in $y_aQ_a$, always with the coefficient $1$.
The monomial $x_1y_ay_b$ occurs in $x_1Q_a$ and $x_1Q_b$, which belong to group (1), and in $y_bQ_a$, but in no other form of group (4) and in no form of the groups (2), (3), (5).
The monomial $y_a^2y_b$ with $a<b$ occurs in $y_aQ_a$, which belongs to group (3), and with the coefficient $-1$ in the form of group (5) attached to the pair $(a,b)$.
It does not occur in the other forms of group (5), since $y_{a'}y_{b'}^2=y_a^2y_b$ would need $a'=b>a=b'$, and it does not occur in group (4), where the only monomials with a square are the $y_{a'}y_{b'}^2$ with $a'<b'$.
So the matrix is block lower triangular, and its diagonal blocks are identity matrices or the negative of an identity matrix.
Its determinant is $\pm1$, and so is the determinant of the minor of the original forms $x_iQ_a$ at these monomials.
\end{proof}

For $c=e$ the following tuples take the place of these forms.

\begin{lemma}\label{app:PB2:full}
Let $e\in\{5,6,7\}$, write the variables as $x_0,y_1,\dots,y_{e-1}$, put $S=y_1+\dots+y_{e-1}$, and let
\[
Q_a=y_a\,(x_0+S-y_a)\qquad(1\le a\le e-1).
\]
Let $q^{(1)}=\sum_{1\le i<j\le e-1}y_iy_j$, and let $q^{(2)}$ be the sum of the monomials $y_iy_j$ over the following pairs $ij$:
\[
e=5:\ 14,\,23,\,34;\qquad e=6:\ 13,\,14,\,25,\,34,\,35;\qquad e=7:\ 12,\,14,\,24,\,36,\,45 .
\]
For $r=1,2$ the $e$ forms $Q_1,\dots,Q_{e-1},q^{(r)}$ are off-diagonal, and the matrix of their coefficients at the monomials $x_0y_1,\dots,x_0y_{e-1},m_r$ is invertible over $\Z$, where $m_r$ is any monomial that occurs in $q^{(r)}$.
The $e^2$ cubic forms obtained by multiplying them with the variables have a square minor of size $e^2$ with integer entries whose determinant is $d_r$, where
\[
(d_1,d_2)=(3,-1)\ \text{for }e=5,\qquad(3,2)\ \text{for }e=6,\qquad(3,2)\ \text{for }e=7 .
\]
Consequently, over a field of characteristic different from $3$ the forms with $r=1$, and over a field of characteristic $3$ the forms with $r=2$, have linearly independent cubic multiples.
\end{lemma}

\begin{proof}
The forms are off-diagonal by construction.
The form $Q_a$ has the coefficient $1$ at $x_0y_a$ and $0$ at $x_0y_b$ for $b\ne a$, and $q^{(r)}$ has no monomial that contains $x_0$.
So the matrix of the coefficients at $x_0y_1,\dots,x_0y_{e-1},m_r$ is triangular with the entries $1$ on the diagonal.
The determinants $d_r$ are obtained by exact computation, which we describe.
The $e^2$ cubic forms are written in the basis of all monomials of degree three, ordered lexicographically for the order $x_0,y_1,\dots,y_{e-1}$ of the variables; this is a matrix of size $e^2\times C_e$ with integer entries.
The minor is formed by the first $e^2$ columns, in this order, that are linearly independent modulo $101$ for $r=1$ and modulo $3$ for $r=2$.
Its determinant over $\Z$ is $d_r$.
Since $d_1$ is prime to every prime other than $3$, and $d_2$ is prime to $3$, the last assertion follows.
\end{proof}

\begin{remark}\label{app:PB2:fullcert}
The computation of \cref{app:PB2:full} is done by the program
\begin{center}
\texttt{continuation\_round34\_full\_deficit\_shift\_audit.py}
\end{center}
in the archive \texttt{29\_round34\_boolean\_gap\_sources}.
It forms the three pairs of integer matrices, selects the minors as described and prints the determinants $d_1,d_2$ for each $e$.
The matrices have $25$, $36$, $49$ rows and $35$, $56$, $84$ columns.
The value $d_1=3$ says nothing in characteristic three, and the second tuple is there to cover this characteristic.
\end{remark}

Next we treat top corrections.
Let $\sigma=(\mathcal P,\mathcal C)$ be a chart and $B$ a ring.
For $q$, $\varphi$ as in \cref{sec:app:PB2:notation} with $\Delta_\sigma(q)$ a unit, and for $\tau=(\tau_1,\dots,\tau_c)\in B^c$, let $G_\sigma(q,\varphi,\tau)$ be the algebra defined as $G_\sigma(q,\varphi)$ in \eqref{eq:PB2:gradedlaw}, except that the product of two generators whose product is the pivot $p_a$ is
\[
x_ix_j=-\sum_{m\in M_2\setminus\mathcal P}q_{a,m}\,[m]+\tau_a\,\ell .
\]
The terms $\tau_a\ell$ are annihilated by every element of the radical, so the triple products, and hence associativity, are the same as for $G_\sigma(q,\varphi)$.
Thus $G_\sigma(q,\varphi,\tau)$ is a structural law with the same quadratic product and cubic map, and $G_\sigma(q,\varphi,0)=G_\sigma(q,\varphi)$.
The universal law of this form lives over $U_\sigma[\tau_1,\dots,\tau_c]$.

\begin{lemma}\label{app:PB2:nongraded}
Let $C=B1\oplus V\oplus W\oplus B\ell$ be a structural law of type $(1,e,h,1)$ over a ring $B$, with a basis $x_1,\dots,x_e$ of $V$.
Suppose that $\beta$ is onto and that $\ker\beta$ has a basis $Q_1,\dots,Q_c$ of the form required by a chart $\sigma$, with $\Delta_\sigma(q)$ a unit.
Then $C$ is isomorphic to $G_\sigma(q,\varphi,\tau)$ for some $\varphi$ and $\tau$.
\end{lemma}

\begin{proof}
For a monomial $m$ of degree two let $m(x)\in C$ be the product of the corresponding generators.
It lies in $W\oplus B\ell$ and its component in $W$ is $\beta(m)$.
The elements $\beta(m)$ with $m\in M_2\setminus\mathcal P$ form a basis of $W$, so the elements $m(x)$ with $m\in M_2\setminus\mathcal P$ span a free complement $W'$ of $B\ell$ in $W\oplus B\ell$.
The decomposition $C=B1\oplus V\oplus W'\oplus B\ell$ is again structural: products of two elements of $V$ lie in $W'\oplus B\ell=W\oplus B\ell$, products of $V$ with $W'$ lie in $VW+VB\ell\subseteq B\ell$, and $W'W'\subseteq(W\oplus B\ell)^2=0$.
Since $\beta(Q_a)=0$, the element $Q_a(x)=p_a(x)+\sum_mq_{a,m}m(x)$ lies in $B\ell$; write it $\tau_a\ell$.
For $x\in V$ and $f\in S_2(B)$ the product $x\,f(x)$ is $x\,\beta(f)$, since $x$ annihilates $\ell$; it equals $\Phi(xf)\ell$, where $\Phi$ is the cubic map of $C$, which vanishes on the forms $x_iQ_a$.
Put $\varphi_m=\Phi(m)$ for $m\in M_3\setminus\mathcal C$.
In the basis $1$, $x_i$, $m(x)$ for $m\in M_2\setminus\mathcal P$, $\ell$ the products of $C$ are then those of $G_\sigma(q,\varphi,\tau)$.
\end{proof}

The top corrections are removed by changing the generators.
For $u=(u_1,\dots,u_e)\in W^e$ put $x'_k=x_k+u_k$.
Write $\mu(w)(x)$ for the coefficient of $\ell$ in the product $xw$, where $x\in V$ and $w\in W$.
Since $W$ annihilates $W\oplus B\ell$ and $V$ annihilates $\ell$,
\begin{equation}\label{eq:PB2:shiftprod}
x'_ix'_j=x_ix_j+\bigl(\mu(u_j)(x_i)+\mu(u_i)(x_j)\bigr)\ell ,
\end{equation}
and products of three elements are unchanged.
For a form $Q=\sum_{i\le j}c_{ij}x_ix_j$ of degree two let
\[
\sigma_Q(u)=\sum_{i\le j}c_{ij}\bigl(\mu(u_j)(x_i)+\mu(u_i)(x_j)\bigr)\in B,
\]
so that $Q(x')=Q(x)+\sigma_Q(u)\ell$.
The map $u\mapsto(\sigma_{Q_1}(u),\dots,\sigma_{Q_c}(u))$ is a linear map $W^e\to B^c$, which we call the shift map of the law.
In the bases $[m]$ of $W$ and the standard basis of $B^c$ it is a matrix $\Sigma$ of size $c\times eh$.
For the universal law of the chart $\sigma$ the entries of $\Sigma$ are elements of $U_\sigma$, because $\mu([m])(x_i)=\Phi(x_im)$.

\begin{lemma}\label{app:PB2:shiftlaw}
In the situation above, let $u\in W^e$ satisfy $\sigma_{Q_a}(u)=-\tau_a$ for all $a$.
Then $G_\sigma(q,\varphi,\tau)$ is isomorphic to the graded law $G_\sigma(q,\varphi)$.
\end{lemma}

\begin{proof}
Put $x'_k=x_k+u_k$ and $[m]'=m(x')$ for $m\in M_2\setminus\mathcal P$, and keep $1$ and $\ell$.
By \eqref{eq:PB2:shiftprod} the elements $[m]'$ differ from the $[m]$ by multiples of $\ell$, so these elements form a basis.
Products of two of the $x'_k$ that are not pivots are, by definition, the elements $[m]'$.
For a pivot, $p_a(x')=Q_a(x')-\sum_mq_{a,m}[m]'$ and $Q_a(x')=(\tau_a+\sigma_{Q_a}(u))\ell=0$.
The products $x'_i[m]'$ equal $x_i\,m(x)=\Phi(x_im)\ell$, because the differences involve only products of $W$ with $W\oplus B\ell$ and of $V$ with $\ell$, which vanish.
All other products of basis elements different from $1$ vanish.
So the products in the new basis are those of $G_\sigma(q,\varphi)$.
\end{proof}

Over a field the shift map has an intrinsic description.
Let $F$ be an algebraically closed field and let $(K,\Phi)$ be a point of the variety $\mathfrak G$ of the proof of \cref{app:PB2:gradedrate}: $K$ is a subspace of dimension $c$ of $S_2(F)$ whose cubic multiples span a space of dimension $ce$, and $\Phi$ is a linear form on $S_3(F)$ that vanishes on them.
Let $W=S_2(F)/K$, and let $\mu(w)(x)=\Phi(xf)$ for $w$ the class of $f$; this is well defined.
For $Q\in K$ and $u\in W^e$ define $\sigma_Q(u)$ by the formula above.
We say that the shift map is onto at $(K,\Phi)$ if the linear map $W^e\to\Hom(K,F)$, $u\mapsto(Q\mapsto\sigma_Q(u))$, is onto.
At a point of $\mathfrak G_\sigma$ this is the condition that the matrix $\Sigma$ has rank $c$, and so the points at which the shift map is onto form an open subset of $\mathfrak G$.

\begin{lemma}\label{app:PB2:shiftwit}
Let $F$ be a field, let $K\subseteq S_2(F)$ be spanned by $c$ linearly independent off-diagonal forms whose $ce$ cubic multiples are linearly independent, and let $\Phi_\Delta$ be the diagonal cubic.
Then $(K,\Phi_\Delta)$ is a point of $\mathfrak G$, and the shift map is onto at $(K,\Phi_\Delta)$.
\end{lemma}

\begin{proof}
The form $\Phi_\Delta$ vanishes on the cubic multiples of off-diagonal forms, so $(K,\Phi_\Delta)\in\mathfrak G$.
Let $w_i\in W$ be the class of $x_i^2$.
Then $\mu(w_i)(x_k)=\Phi_\Delta(x_kx_i^2)=\delta_{ik}$.
Fix $i\ne j$ and $\lambda\in F$, and let $u$ have the component $\lambda w_i$ at the index $j$ and zero components elsewhere.
In the sum that defines $\sigma_Q(u)$ only the monomials that contain $x_j$ contribute.
For the monomial $x_ix_j$ the contribution is $c_{ij}\lambda\,\mu(w_i)(x_i)=\lambda c_{ij}$.
For $x_j^2$ it is $2c_{jj}\lambda\,\mu(w_i)(x_j)=0$, and for $x_jx_k$ with $k\ne i,j$ it is $c_{jk}\lambda\,\mu(w_i)(x_k)=0$.
So $\sigma_Q(u)=\lambda\,c_{ij}(Q)$, where $c_{ij}(Q)$ is the coefficient of $x_ix_j$ in $Q$.
Doing this for every pair $i<j$, we see that the image of the shift map contains the linear forms $Q\mapsto\sum_{i<j}\lambda_{ij}c_{ij}(Q)$ for all families $(\lambda_{ij})$.
A linear form on $K$ that vanishes on all of these vanishes on every $Q\in K$ whose off-diagonal coefficients vanish, and these are only $Q=0$, since $K$ consists of off-diagonal forms.
So the image is $\Hom(K,F)$.
\end{proof}

\begin{proposition}\label{app:PB2:structural}
Let $1\le c\le e$.
Suppose that every graded law of type $(1,e,h,1)$ of every chart has optimal multiplication rate over every nonzero commutative ring.
Suppose further that for each prime $p$, and for $p=0$, there are $c$ linearly independent off-diagonal forms with integer coefficients whose $ce$ cubic multiples are linearly independent over the prime field of characteristic $p$.
Then statement (b) of \cref{app:PB2:concl} holds: every structural law of type $(1,e,h,1)$ over a nonzero commutative ring that has onto quadratic product and independent consequences has optimal multiplication rate, whatever its pairing and its top corrections.
Moreover, over an algebraically closed field every such law is smoothable, provided that every graded law over that field is smoothable.
\end{proposition}

The proof has two parts.
The universal law of a chart with arbitrary top corrections is reduced to the graded laws by \cref{app:PB2:shiftlaw}, over a ring in which the shift map acquires a right inverse; this ring is a pure extension because the shift map is onto at a point of every characteristic.
An arbitrary law is then covered by finitely many charts.

\begin{proof}
Step 1 (one chart).
Let $\sigma$ be a chart with $U_\sigma\ne0$, and let $\Sigma$ be the shift matrix of the universal law $G_\sigma(q,\varphi,\tau)$ over $U_\sigma[\tau]=U_\sigma[\tau_1,\dots,\tau_c]$.
For every set $\mathcal I$ of $c$ columns of $\Sigma$ let $\lambda_{\mathcal I}$ be an indeterminate, and put
\[
\Xi=\sum_{\mathcal I}\lambda_{\mathcal I}\det\Sigma_{\mathcal I},\qquad R=U_\sigma[\tau][\lambda_{\mathcal I}][\Xi^{-1}],
\]
where $\Sigma_{\mathcal I}$ is the square submatrix on the columns $\mathcal I$.
Let $\iota_{\mathcal I}$ be the matrix that places a vector indexed by $\mathcal I$ into the coordinates $\mathcal I$, and let $\operatorname{adj}$ be the adjugate matrix.
Over $R$ the matrix
\[
\Sigma^+=\Xi^{-1}\sum_{\mathcal I}\lambda_{\mathcal I}\,\iota_{\mathcal I}\operatorname{adj}(\Sigma_{\mathcal I})
\]
satisfies $\Sigma\Sigma^+=\Xi^{-1}\sum_{\mathcal I}\lambda_{\mathcal I}\Sigma_{\mathcal I}\operatorname{adj}(\Sigma_{\mathcal I})=\Xi^{-1}\sum_{\mathcal I}\lambda_{\mathcal I}\det(\Sigma_{\mathcal I})\,\mathrm{I}=\mathrm{I}$.
So $u=-\Sigma^+\tau$ solves the system of \cref{app:PB2:shiftlaw}, and the universal law over $R$ is isomorphic to a graded law of the chart over $R$.
By the hypothesis it has optimal multiplication rate over $R$.

We show that $U_\sigma[\tau]\subseteq R$ is pure as an inclusion of abelian groups.
The ring $R$ is a localization of a polynomial ring over the torsion-free ring $U_\sigma$, so it is torsion-free.
Let $p$ be a prime with $U_\sigma/pU_\sigma\ne0$; this ring is a domain, and so is $(U_\sigma/pU_\sigma)[\tau,\lambda]$.
The map $U_\sigma[\tau]/p\to R/pR$ is the localization of this domain at the class of $\Xi$, preceded by the inclusion of $(U_\sigma/pU_\sigma)[\tau]$ into the polynomial ring in the $\lambda_{\mathcal I}$.
It is injective as soon as the class of $\Xi$ is not zero, that is, as soon as some $\det\Sigma_{\mathcal I}$ is not zero in $U_\sigma/pU_\sigma$.
Let $F$ be an algebraic closure of $\F_p$.
The points of $\mathfrak G_\sigma$ over $F$ correspond to the homomorphisms $U_\sigma\to F$, and $\mathfrak G_\sigma$ is not empty because $U_\sigma/pU_\sigma\ne0$.
By the second hypothesis and \cref{app:PB2:shiftwit} the open subset of $\mathfrak G$ where the shift map is onto is not empty, and $\mathfrak G$ is irreducible, so this subset meets the nonempty open subset $\mathfrak G_\sigma$.
At a point of the intersection some $\det\Sigma_{\mathcal I}$ does not vanish, so it is not zero in $U_\sigma/pU_\sigma$.
The same argument with an algebraic closure of $\Q$ shows that $U_\sigma[\tau]\to R$ is injective.
By \cref{src:14.8:lem1} the inclusion is pure, and by \cref{src:2.5} the universal law $G_\sigma(q,\varphi,\tau)$ has optimal multiplication rate over $U_\sigma[\tau]$.
So has every law $G_\sigma(q,\varphi,\tau)$ over a nonzero ring, by base change.

\smallskip\noindent
Step 2 (an arbitrary law).
Let $A$ be a nonzero ring and $C=A1\oplus V\oplus W\oplus A\ell$ a law as in the statement, with a basis $x_1,\dots,x_e$ of $V$.
The map $\beta\colon S_2(A)\to W$ is an onto map of free modules, so it splits and $K=\ker\beta$ is a direct summand of $S_2(A)$, locally free of rank $c$.
Let $\mathfrak m$ be a maximal ideal of $A$, with residue field $\kappa$.
Since $K$ is a direct summand, $K\otimes\kappa$ maps injectively to $S_2(\kappa)$, and its image is the kernel of $\beta\otimes\kappa$, of dimension $c$.
Choose a set $\mathcal P$ of $c$ monomials of degree two at which the coefficients of a basis of this image form an invertible matrix.
By the condition of independent consequences the $ce$ cubic multiples of this image are linearly independent; choose a set $\mathcal C$ of $ce$ monomials of degree three at which their coefficients form an invertible matrix.
A finitely generated projective module is free on a neighborhood of each prime, and an element of $A$ whose image in $\kappa$ is not zero becomes a unit after inverting a suitable element outside $\mathfrak m$.
So there is an element $s\notin\mathfrak m$ such that $K_s$ is free, the coefficients of a basis of $K_s$ at $\mathcal P$ form an invertible matrix over $A_s$, and, after multiplying the basis by the inverse of this matrix, the determinant $\Delta_\sigma(q)$ for the chart $\sigma=(\mathcal P,\mathcal C)$ is a unit of $A_s$.
By \cref{app:PB2:nongraded} the law $C\otimes A_s$ is isomorphic to a law $G_\sigma(q,\varphi,\tau)$ over $A_s$, and by Step 1 it has optimal multiplication rate.
The open sets $\operatorname{Spec}A_s$ obtained in this way cover $\operatorname{Spec}A$, and since $\operatorname{Spec}A$ is quasi-compact finitely many of them, for $s_1,\dots,s_r$, suffice.
The ring $A'=A_{s_1}\times\dots\times A_{s_r}$ is faithfully flat over $A$, hence a pure extension of $A$.
The asymptotic rank over a finite product of rings is the largest of the asymptotic ranks over the factors, because decompositions over the factors can be completed by zero terms to a common length and combined coordinate by coordinate.
So $C\otimes A'$ has optimal multiplication rate, and \cref{src:2.4} gives the same over $A$.

\smallskip\noindent
Step 3 (smoothability).
Let $F$ be an algebraically closed field and assume that the graded laws over $F$ are smoothable.
Over $F$ every law as in the statement is isomorphic to some $G_\sigma(q,\varphi,\tau)$, by Step 2 with $A=F$.
The parameters $(q,\varphi,\tau)$ of a chart $\sigma$ with $\mathfrak G_\sigma$ not empty range over the irreducible variety $\mathfrak G_\sigma\times F^c$, and the structure constants are regular functions on it.
So the parameters whose law is smoothable form a closed subset.
It contains the subset where $\Sigma$ has rank $c$, because there the law is isomorphic to a graded law by \cref{app:PB2:shiftlaw}, and graded laws over $F$ are smoothable by assumption.
This subset is open, and it is not empty by the argument of Step 1 applied to the field $F$; hence it is dense.
So all laws $G_\sigma(q,\varphi,\tau)$ over $F$ are smoothable.
\end{proof}

\begin{proposition}\label{app:PB2:normalized}
Let $1\le c\le e$, and suppose that $e\ge3$, so that $h=D_e-c\ge\binom e2\ge e$.
Suppose that statement (b) of \cref{app:PB2:concl} holds, and that the second hypothesis of \cref{app:PB2:structural} holds.
Then statement (a) of \cref{app:PB2:concl} holds.
If moreover the laws of statement (b) over an algebraically closed field are smoothable, then every normalized law of type $(1,e,h,1)$ over that field is smoothable.
\end{proposition}

\begin{proof}
Fix the active rank $k$ with $1\le k\le e$.
As recalled after \cref{src:15.2:def1}, a normalized law with bases $x_1,\dots,x_e$ and $u_1,\dots,u_h$ is given by the following coefficients, which are arbitrary: the values $\Phi_{abc}$ of a symmetric cubic array in the active variables $x_1,\dots,x_k$, which give the components $\beta^c_{ab}=\Phi_{abc}$ of $x_ax_b$ along $u_c$ for $a,b,c\le k$; the components $\beta^j_{ab}$ of $x_ax_b$ along the inactive vectors $u_j$, $j>k$; and the top corrections $\tau_{ab}$.
The components $\beta^c_{ab}$ with $c\le k$ and $a>k$ or $b>k$ are zero.
Let $N_k$ be the polynomial ring over $\Z$ in these coefficients.
Every normalized law of active rank $k$ over a ring is a base change of the universal normalized law over $N_k$.

For a set $\mathcal P$ of $c$ monomials of degree two let $\delta_{\mathcal P}\in N_k$ be the determinant of the square matrix that expresses the elements $\beta(m)$, $m\in M_2\setminus\mathcal P$, in the basis $u_1,\dots,u_h$.
Where $\delta_{\mathcal P}$ is invertible, $\beta$ is onto and its kernel has a unique basis $Q_1,\dots,Q_c$ of the form required by a chart with quadratic pivots $\mathcal P$; let $\Delta_{\mathcal P,\mathcal C}\in N_k[\delta_{\mathcal P}^{-1}]$ be the determinant $\Delta_\sigma(q)$ of this basis for $\sigma=(\mathcal P,\mathcal C)$.
Put $N_\sigma=N_k[(\delta_{\mathcal P}\Delta_{\mathcal P,\mathcal C})^{-1}]$ and let $N'$ be the product of the rings $N_\sigma$ over all charts $\sigma$.
Over each $N_\sigma$ the universal normalized law has onto quadratic product and independent consequences, so by (b) it has optimal multiplication rate over $N_\sigma$, and therefore over the finite product $N'$.

We show that $N_k\subseteq N'$ is pure as an inclusion of abelian groups.
The ring $N'$ is torsion-free.
Let $p$ be a prime or zero, and let $q_1,\dots,q_c$ be off-diagonal forms as in the hypothesis for this characteristic.
We construct a normalized law of active rank $k$ over the prime field $F_0$ of characteristic $p$ at which some $\delta_{\mathcal P}\Delta_{\mathcal P,\mathcal C}$ is not zero.
Let $K$ be the span of the $q_a$.
Since the $q_a$ are linearly independent, there is a set $\mathcal P$ of $c$ monomials at which their coefficients form an invertible matrix, and all these monomials are off-diagonal, because the $q_a$ have no other monomials.
The other $h$ monomials of degree two include the $e$ squares.
Let $\beta$ map the active squares $x_1^2,\dots,x_k^2$ to $u_1,\dots,u_k$, the other monomials outside $\mathcal P$ bijectively to $u_{k+1},\dots,u_h$, and each pivot to the element determined by $\beta(K)=0$.
Since the elements of $K$ are off-diagonal, $\beta(p)$ has no component along $u_1,\dots,u_k$ for a pivot $p$.
Hence the component of $\beta(x_ax_b)$ along $u_c$, for $c\le k$, is $1$ if $a=b=c$ and $0$ otherwise.
These are the coefficients of a normalized law with the diagonal cubic array on the active variables and with zero top corrections.
Its quadratic product is onto with kernel $K$, so $\delta_{\mathcal P}=\pm1$, and $\Delta_{\mathcal P,\mathcal C}\ne0$ for a suitable $\mathcal C$, because the cubic multiples of $K$ are linearly independent.
Hence the image of $\delta_{\mathcal P}\Delta_{\mathcal P,\mathcal C}$ in $N_k\otimes F_0$, a polynomial ring over $F_0$, is not zero, and the localization $N_k\otimes F_0\to N_\sigma\otimes F_0$ is injective.
So $N_k/pN_k\to N'/pN'$ is injective for every prime $p$, and $N_k\to N'$ is injective.
By \cref{src:14.8:lem1} the inclusion is pure, and \cref{src:2.5} gives optimal multiplication rate over $N_k$, hence for every normalized law of active rank $k$ by base change.

For the last assertion let $F$ be algebraically closed.
The normalized laws of active rank $k$ over $F$ are the points of the affine space of their coefficients, and those that are smoothable form a closed subset.
The laws at which some $\delta_{\mathcal P}\Delta_{\mathcal P,\mathcal C}$ does not vanish form an open subset, which is not empty by the construction above, hence dense.
They are laws as in (b), smoothable by assumption.
So all normalized laws of active rank $k$ over $F$ are smoothable.
\end{proof}

\begin{proposition}\label{app:PB2:fields}
Let $e\ge3$ and $1\le c\le e$, and let $F$ be an algebraically closed field.
If every normalized law of type $(1,e,h,1)$ over $F$ of every active rank $k\ge1$ is smoothable, then every local algebra over $F$ with radical Hilbert function $(1,e,h,1)$ is smoothable.
\end{proposition}

\begin{proof}
Let $B$ be such an algebra, with maximal ideal $\mathfrak m$, so that $\mathfrak m^4=0$ and the layers $\mathfrak m/\mathfrak m^2$, $\mathfrak m^2/\mathfrak m^3$, $\mathfrak m^3$ have dimensions $e$, $h$, $1$.
Choose a complement $V$ of $\mathfrak m^2$ in $\mathfrak m$ and a complement $W$ of $\mathfrak m^3$ in $\mathfrak m^2$, and put $L=\mathfrak m^3$.
Then $VV\subseteq\mathfrak m^2=W\oplus L$, $VW\subseteq\mathfrak m^3=L$, $W^2\subseteq\mathfrak m^4=0$ and $L\mathfrak m=0$, so $B=F1\oplus V\oplus W\oplus L$ is a structural law.
Since $\mathfrak m^3=\mathfrak m\cdot\mathfrak m^2=VW+V\mathfrak m^3+\mathfrak m^2\mathfrak m^2=VW$, the pairing $V\times W\to L$ is not zero; let $k\ge1$ be its rank.
Choosing bases of $V$ and $W$ adapted to this pairing, we get a normalized pairing of active rank $k$.
So $B$ is a normalized law, and it is smoothable by hypothesis.
\end{proof}

\begin{remark}\label{app:PB2:rank0}
A normalized law of active rank zero has $VW=0$.
Then the product of $V$ with $W\oplus L$ is zero, and $W\oplus L$ annihilates the whole radical.
So the law is an algebra with radical of cube zero of type $(1,e,h+1)$, with second layer $W\oplus L$.
Since $c\le e$ we have $h+1=\binom e2+e-c+1\ge\binom e2-2$, and such algebras are covered by part (b) of \cref{src:15.1}.
\end{remark}

We collect the results of this paragraph and of the previous one.

\begin{theorem}\label{app:PB2:criterion}
Let $e\ge3$ and $1\le c\le e$, and suppose that one of the following holds:
\begin{enumerate}[label=(\roman*)]
\item $c\le e-1$;
\item $c=e$ and $e\in\{5,6,7\}$.
\end{enumerate}
If there is a witness for $(e,c)$ over an algebraic closure of each prime field, then the positive conclusions hold at $(e,c)$.
\end{theorem}

\begin{proof}
By \cref{app:PB2:gradedrate} every graded law of every chart has optimal multiplication rate over every nonzero ring and is smoothable over every algebraically closed field.
The second hypothesis of \cref{app:PB2:structural} holds by \cref{app:PB2:sharedcross} in case (i) and by \cref{app:PB2:full} in case (ii); in both lemmas the forms have integer coefficients, and their cubic multiples are independent over the prime fields of the characteristics indicated there.
\Cref{app:PB2:structural} gives statement (b) of \cref{app:PB2:concl} and the smoothability of the laws of (b) over algebraically closed fields.
\Cref{app:PB2:normalized} gives statement (a) and the smoothability of all normalized laws over algebraically closed fields, and \cref{app:PB2:fields} gives statement (c).
\end{proof}

\subsubsection{The row \texorpdfstring{$c=\lfloor 2e/3\rfloor+1$}{c = floor(2e/3)+1}}\label{sec:app:PB2:rowsec}

We now prove part (ii) of \cref{src:15.2}.
The value $c=\lfloor2e/3\rfloor+1$ is $2t+3$ when $e=3t+4$ and $2t+4$ when $e=3t+5$, for an integer $t\ge0$.
In both cases we take one chain with more equations than the curves of the band and $t$ blocks of type $3$, and we construct points that separate the functions of degree at most three to first order.
The construction is the elimination by supports of \cref{sec:app:PB1}, with grids of a different shape, and we give it in full.

\begin{theorem}\label{app:PB2:rows}
Let $e\ge2$ with $e\equiv1$ or $e\equiv2\pmod3$, and let $c=\lfloor2e/3\rfloor+1$.
Then the positive conclusions hold at $(e,c)$, in the sense of \cref{app:PB2:concl}.
\end{theorem}

The smallest case $e=2$, $c=2$ is elementary and is treated at the end of the proof.
For $e=1$ the value $c=1$ gives $h=D_1-1=0$; there is no second layer, no local algebra has the Hilbert function $(1,1,0,1)$, and structural laws of this type have length three, so that the statements are covered by \cref{src:4.3} and are empty over fields.
The cases $e=4$ and $e=5$, which are $t=0$, are included in the theorem and in its proof.

The witnesses for the rows come from points that separate functions.

\begin{lemma}\label{app:PB2:septowitness}
Let $X$ be a product of chains over an algebraically closed field $F$, with $e$ coordinates and $c$ equations.
Suppose that there are points $\xi_1,\dots,\xi_N$ of $X$, not necessarily distinct, with $N\le n_2$, such that every $g\in J_3(X)$ that vanishes at these points together with its derivatives with respect to the parameters of all the chains is zero.
Then there is a witness for $(e,c)$ over $F$.
\end{lemma}

\begin{proof}
Repeating one of the points we may assume $N=n_2$.
We use the choices of \cref{app:PB2:graphwitness}: $\mathcal P_0$ and $\mathcal C_0$ are the monomials that are not selected, and $I$ is the set of the indices of the coordinates $x$ of the chains.
Then conditions (a) and (b) of \cref{app:PB2:witness} hold for all points of $X$, and $\mathcal B_2$, $\mathcal B_3$ restrict to bases of $J_2(X)$, $J_3(X)$ by \cref{app:PB2:product}.
A point of $X$ is given by its parameters, which form a point of the irreducible variety $T=(F^\times)^b$, where $b$ is the number of chains.
For $\xi\in X$ the vector $\mathbf t_i(\xi)$ is the derivative of the parametrization of the corresponding chain, so $\partial_{\mathbf t_i(\xi)}g(\xi)$ is the derivative at $\xi$ of the restriction of $g$ to $X$, as a function of the parameters, with respect to the parameter of that chain.

The lists of $n_2$ points of $X$ that separate $J_3(X)$ to first order, as in the statement, form an open subset of $T^{n_2}$: the condition is that the matrix of the values and the derivatives of the basis $\mathcal B_3$ at the points has rank $n_3$.
This open subset is not empty by hypothesis.
The lists for which the matrix $(m(\xi_j))$, with $m\in\mathcal B_2$ and $1\le j\le n_2$, is invertible also form an open subset.
It is not empty, because the $n_2$ functions in $\mathcal B_2$ are linearly independent on $X$.
In fact, suppose that $k-1$ of the functions and points $\xi_1,\dots,\xi_{k-1}$ have a nonzero determinant of values.
For a further function, the determinant of size $k$ that includes a new point $\xi_k$, expanded along the row of this point, is a combination of the $k$ functions in which the new function has a nonzero coefficient.
So it is not zero for a suitable point $\xi_k$, and after $n_2$ steps the whole matrix is invertible.
Two nonempty open subsets of the irreducible variety $T^{n_2}$ meet; we choose points $\xi_1,\dots,\xi_{n_2}$ with both properties.

Let $L_1,\dots,L_{n_2}\in J_2(X)$ be the Lagrange functions of these points, with $L_j(\xi_i)=\delta_{ij}$.
Each $L_j$ is a nonzero function on $X$, that is, a nonzero Laurent polynomial in the parameters, so there is a point $\xi_n\in X$ at which none of them vanishes.
The weights of \eqref{eq:PB2:wweights} are then $\omega_n=1$ and $\omega_j=-L_j(\xi_n)\ne0$ for $j\le n_2$, since $g=\sum_jg(\xi_j)L_j$ for $g\in J_2(X)$.
Conditions (a), (b), (c) of \cref{app:PB2:witness} hold.
For (d), let $\lambda\in F^{\mathcal B_3}$ be orthogonal to the first two groups of columns of the joint differential, and put $g=\sum_{m\in\mathcal B_3}\lambda_mm$.
The columns \eqref{eq:PB2:colV} give $g(\xi_j)=0$ for all $j$.
The columns \eqref{eq:PB2:colT} give $\omega_j\,\partial_{\mathbf t_i(\xi_j)}g(\xi_j)=0$, and $\omega_j\ne0$ for $j\le n_2$.
So the restriction of $g$ to $X$ vanishes at $\xi_1,\dots,\xi_{n_2}$ together with its derivatives with respect to all the parameters, hence it is zero, and $\lambda=0$ because $\mathcal B_3$ restricts to a basis of $J_3(X)$.
So already the first two groups of columns have rank $n_3$.
\end{proof}

\paragraph{Groups, grids and supports.}
Let $X$ be a product of chains over an algebraically closed field $F$.
We partition the set of chains into groups.
A group $\Gamma$ has the parameter space $T_\Gamma=(F^\times)^{\Gamma}$, whose coordinates are the parameters $s_m$ of the chains $m\in\Gamma$, and the point $1_\Gamma$ all of whose coordinates are $1$.
The local functions of $\Gamma$ are the products $\prod_{m\in\Gamma}f_m$ of local functions $f_m$ of the chains of $\Gamma$ whose degrees add up to at most three; the degree of such a product is the sum of the degrees.
They are Laurent polynomials in the parameters of $\Gamma$.
For a local function $f$ of positive degree we put $\tilde f=f-f(1_\Gamma)$ and call it anchored.
For a set $S$ of groups, an anchored product with support $S$ is a product $\prod_{\Gamma\in S}\tilde f_\Gamma$ in which $f_\Gamma$ is a local function of positive degree of $\Gamma$; its degree is the sum of the degrees of the $f_\Gamma$.
The anchored product with empty support is the constant $1$.

\begin{lemma}\label{app:PB2:supports}
Let $X$ be a product of chains whose chains are partitioned into groups, and let $d\le3$.
The anchored products of degree at most $d$ form a basis of $J_d(X)$.
Every $G\in J_3(X)$ has a unique decomposition $G=\sum_SG_S$ over the sets $S$ of at most three groups, in which $G_S$ is a combination of anchored products with support $S$.
The function $G_S$ depends only on the parameters of the chains in the groups of $S$.
If $S$ has three elements, all the local functions that occur in $G_S$ have degree one.
\end{lemma}

\begin{proof}
A product of local functions of the groups, one for each group, is a product of local functions of the chains, and conversely.
So by \cref{app:PB2:product}(ii) the products of local functions of the groups of degree at most $d$ form a basis of $J_d(X)$.
A product of local functions of positive degree with support $S$ is the product of the functions $\tilde f_\Gamma+f_\Gamma(1_\Gamma)$.
Expanding it we get the anchored product of the same functions plus a combination of anchored products of the same functions on proper subsets of $S$.
So the anchored products are obtained from the first basis by a triangular matrix with ones on the diagonal, when both families are ordered by the size of the support, and they form a basis.
The decomposition collects the terms with the same support.
A support has at most three elements because each factor has degree at least one, and if it has three elements each factor has degree one.
\end{proof}

\begin{definition}\label{app:PB2:grid}
Let the chains of $X$ be partitioned into groups.
A grid system consists of the following data, for each of three grids $g=1,2,3$:
\begin{enumerate}[label=(\roman*)]
\item for each group $\Gamma$, a baseline $b^g_\Gamma\in T_\Gamma$, a list $\mathsf P^g_\Gamma$ of points of $T_\Gamma$, called primary replacements, and a list $\mathsf O^g_\Gamma$ of points of $T_\Gamma$, called further replacements;
\item for each pair of distinct groups $\Gamma,\Gamma'$, taken in a fixed order, a set $\mathsf R^g_{\Gamma\Gamma'}\subseteq\mathsf P^g_\Gamma\times\mathsf P^g_{\Gamma'}$ of retained pairs.
\end{enumerate}
Let $b^g\in X$ be the point whose parameters are the baselines $b^g_\Gamma$.
For a point $\xi\in X$ and $\alpha\in T_\Gamma$ we write $\xi[\Gamma\leftarrow\alpha]$ for the point that agrees with $\xi$ except that the parameters of $\Gamma$ are $\alpha$.
The nodes of the grid system are, for each $g$, the baseline point $b^g$, the single nodes $b^g[\Gamma\leftarrow\alpha]$ for $\alpha\in\mathsf P^g_\Gamma$ or $\alpha\in\mathsf O^g_\Gamma$, and the pair nodes $b^g[\Gamma\leftarrow\alpha][\Gamma'\leftarrow\beta]$ for $(\alpha,\beta)\in\mathsf R^g_{\Gamma\Gamma'}$.
They are counted with multiplicity.
\end{definition}

The numbers of replacements and the retained pairs form the pattern of the grid system.
For a fixed pattern the grid system is a point of the parameter space, the product over $g$ and $\Gamma$ of the tori that contain the baselines and the replacements.
This space is irreducible.

We now define the local matrices.
For a group $\Gamma$, a grid $g$ and a point $\alpha\in T_\Gamma$, let $D^g_\Gamma(\alpha)$ be the vector with the entries $f(\alpha)-f(b^g_\Gamma)$, indexed by the local functions $f$ of positive degree of $\Gamma$, and for a chain $m\in\Gamma$ let $V_{\Gamma,m}(\alpha)$ be the vector with the entries $\partial f/\partial s_m(\alpha)$.
We write $D^{g,1}_\Gamma(\alpha)$ and $V^1_{\Gamma,m}(\alpha)$ for the vectors formed by the entries indexed by the local functions of degree one.
For vectors $a$, $a'$ indexed by sets $\mathcal F$, $\mathcal F'$, the vector $a\otimes a'$ is indexed by the pairs $(f,f')\in\mathcal F\times\mathcal F'$ and has the entries $a_fa'_{f'}$; triple products are defined in the same way.

\begin{definition}\label{app:PB2:local}
Let a grid system be given.
\begin{enumerate}[label=(\roman*)]
\item The single matrix of a group $\Gamma$ has its columns indexed by the local functions of positive degree of $\Gamma$.
For each $g$ its rows are the vectors $V_{\Gamma,m}(\alpha)$ for $\alpha=b^g_\Gamma$ and for $\alpha$ in $\mathsf P^g_\Gamma$ or $\mathsf O^g_\Gamma$, and $m\in\Gamma$, and the vectors $D^g_\Gamma(\alpha)$ for $\alpha$ in $\mathsf P^g_\Gamma$ or $\mathsf O^g_\Gamma$.
\item The pair matrix of two groups $\Gamma,\Gamma'$ has its columns indexed by the pairs $(f,f')$ of local functions of positive degree of $\Gamma$ and $\Gamma'$ with $\deg f+\deg f'\le3$.
For each $g$ its rows are the restrictions to these pairs of the following vectors:
\begin{align*}
&D^g_\Gamma(\alpha)\otimes D^g_{\Gamma'}(\beta),\ V_{\Gamma,m}(\alpha)\otimes D^g_{\Gamma'}(\beta),\ D^g_\Gamma(\alpha)\otimes V_{\Gamma',m'}(\beta)&&\text{for }(\alpha,\beta)\in\mathsf R^g_{\Gamma\Gamma'},\ m\in\Gamma,\ m'\in\Gamma';\\
&D^g_\Gamma(\alpha)\otimes V_{\Gamma',m'}(b^g_{\Gamma'})&&\text{for }\alpha\in\mathsf P^g_\Gamma\text{ or }\mathsf O^g_\Gamma,\ m'\in\Gamma';\\
&V_{\Gamma,m}(b^g_\Gamma)\otimes D^g_{\Gamma'}(\beta)&&\text{for }\beta\in\mathsf P^g_{\Gamma'}\text{ or }\mathsf O^g_{\Gamma'},\ m\in\Gamma.
\end{align*}
\item The triple matrix of three distinct groups $\Gamma_1,\Gamma_2,\Gamma_3$ has its columns indexed by the triples $(f_1,f_2,f_3)$ of local functions of degree one of $\Gamma_1,\Gamma_2,\Gamma_3$.
For each $g$ and each of the three ways to choose one of the groups, called $\Gamma''$, with the other two called $\Gamma$ and $\Gamma'$ in their fixed order, its rows are the vectors
\[
D^{g,1}_\Gamma(\alpha)\otimes D^{g,1}_{\Gamma'}(\beta)\otimes V^1_{\Gamma'',m''}(b^g_{\Gamma''})\qquad\text{for }(\alpha,\beta)\in\mathsf R^g_{\Gamma\Gamma'},\ m''\in\Gamma'',
\]
with the factors arranged in the order $\Gamma_1,\Gamma_2,\Gamma_3$.
\end{enumerate}
\end{definition}

The entries of a local matrix are Laurent polynomials with integer coefficients in the baselines and replacements of the groups involved, and of no other group.
Whether a local matrix has rank equal to its number of columns is therefore an open condition on the parameter space, which depends on the parameters of at most three groups.
When two groups consist of the same kinds of chains and have the same pattern, their single matrices are the same function of their parameters, and similarly for pairs and triples.

\begin{lemma}\label{app:PB2:elim}
Suppose that every single, pair and triple matrix of a grid system has rank equal to its number of columns.
Then the nodes separate $J_3(X)$ to first order: if $G\in J_3(X)$ vanishes at every node together with its derivatives with respect to the parameters of all the chains, then $G=0$.
\end{lemma}

The idea is that a suitable alternating sum of values or derivatives at four nodes sees only the functions that depend on two or three given groups, because every other component of $G$ cancels in the sum.
So the components of $G$ can be killed in the order triples, pairs, single groups, constant.

\begin{proof}
Let $G$ be as in the statement and let $G=\sum_SG_S$ be its decomposition by \cref{app:PB2:supports}.
For a chain $m$ we write $\partial_m$ for the derivative with respect to $s_m$.
Note that $\tilde f(\alpha)-\tilde f(\beta)=f(\alpha)-f(\beta)$ and $\partial_m\tilde f=\partial_mf$.

Step 1 (triples).
Fix three distinct groups, a grid $g$, a choice of $\Gamma''$ among them with the other two $\Gamma,\Gamma'$, a retained pair $(\alpha,\beta)\in\mathsf R^g_{\Gamma\Gamma'}$ and a chain $m''\in\Gamma''$.
Write $b=b^g$.
The four points $b$, $b[\Gamma\leftarrow\alpha]$, $b[\Gamma'\leftarrow\beta]$ and $b[\Gamma\leftarrow\alpha][\Gamma'\leftarrow\beta]$ are nodes, so
\[
\partial_{m''}G\bigl(b[\Gamma\leftarrow\alpha][\Gamma'\leftarrow\beta]\bigr)-\partial_{m''}G\bigl(b[\Gamma\leftarrow\alpha]\bigr)-\partial_{m''}G\bigl(b[\Gamma'\leftarrow\beta]\bigr)+\partial_{m''}G(b)=0 .
\]
Consider the contribution of a component $G_S$ to this sum.
If $\Gamma''\notin S$, then $\partial_{m''}G_S=0$.
If $\Gamma\notin S$, then $G_S$ and its derivatives do not depend on the parameters of $\Gamma$, so the first two terms cancel, and so do the last two.
The same holds if $\Gamma'\notin S$.
Since supports have at most three elements, only the component with $S=\{\Gamma,\Gamma',\Gamma''\}$ contributes.
Write it as $\sum T_{f_1f_2f_3}\tilde f_1\tilde f_2\tilde f_3$ with local functions of degree one.
Its contribution is
\[
\sum T_{f_1f_2f_3}\bigl(f_\Gamma(\alpha)-f_\Gamma(b^g_\Gamma)\bigr)\bigl(f_{\Gamma'}(\beta)-f_{\Gamma'}(b^g_{\Gamma'})\bigr)\,\partial_{m''}f_{\Gamma''}(b^g_{\Gamma''}),
\]
where $f_\Gamma$, $f_{\Gamma'}$, $f_{\Gamma''}$ denote the factors $f_1,f_2,f_3$ that belong to these groups.
This is the product of the coefficient vector $T$ with a row of the triple matrix.
So $T$ is orthogonal to all rows of the triple matrix, and $T=0$ because the matrix has rank equal to its number of columns.
Hence all components with three groups vanish.

Step 2 (pairs).
Now $G$ is the sum of its components with at most two groups.
Fix two groups $\Gamma,\Gamma'$ and a grid $g$, and write $b=b^g$.
For $(\alpha,\beta)\in\mathsf R^g_{\Gamma\Gamma'}$ the alternating sum of the values of $G$ at the same four nodes as in Step 1 is zero, and the argument of Step 1 shows that only $G_{\{\Gamma,\Gamma'\}}$ contributes to it.
Its contribution is the product of the coefficient vector of $G_{\{\Gamma,\Gamma'\}}$ with $D^g_\Gamma(\alpha)\otimes D^g_{\Gamma'}(\beta)$.
For $m\in\Gamma$ the difference $\partial_mG(b[\Gamma\leftarrow\alpha][\Gamma'\leftarrow\beta])-\partial_mG(b[\Gamma\leftarrow\alpha])$ is zero.
The components without $\Gamma$ do not contribute, since $\partial_m$ kills them, and the components without $\Gamma'$ do not contribute, since the two points differ only in the parameters of $\Gamma'$.
So only $G_{\{\Gamma,\Gamma'\}}$ contributes, and its contribution is the product of its coefficient vector with $V_{\Gamma,m}(\alpha)\otimes D^g_{\Gamma'}(\beta)$.
In the same way the derivatives with respect to the chains of $\Gamma'$ at the pair node and at $b[\Gamma'\leftarrow\beta]$ give the rows $D^g_\Gamma(\alpha)\otimes V_{\Gamma',m'}(\beta)$.
For a single replacement $\alpha$ of $\Gamma$ and $m'\in\Gamma'$ the difference $\partial_{m'}G(b[\Gamma\leftarrow\alpha])-\partial_{m'}G(b)$ is zero, and by the same reasoning it is the product of the coefficient vector of $G_{\{\Gamma,\Gamma'\}}$ with $D^g_\Gamma(\alpha)\otimes V_{\Gamma',m'}(b^g_{\Gamma'})$.
The rows $V_{\Gamma,m}(b^g_\Gamma)\otimes D^g_{\Gamma'}(\beta)$ arise in the same way.
In all these products only the columns of the pair matrix occur, because $G_{\{\Gamma,\Gamma'\}}$ is a combination of anchored products $\tilde f\tilde f'$ with $\deg f+\deg f'\le3$.
So the coefficient vector is orthogonal to all rows of the pair matrix, and $G_{\{\Gamma,\Gamma'\}}=0$.

Step 3 (single groups).
Now $G=G_\emptyset+\sum_\Gamma G_{\{\Gamma\}}$.
Fix $\Gamma$ and $g$.
For $\alpha=b^g_\Gamma$ or a single replacement $\alpha$ of $\Gamma$, and $m\in\Gamma$, the derivative $\partial_mG(b^g[\Gamma\leftarrow\alpha])$ equals $\partial_mG_{\{\Gamma\}}(\alpha)$, which is the product of the coefficient vector of $G_{\{\Gamma\}}$ with $V_{\Gamma,m}(\alpha)$.
For a single replacement $\alpha$ the difference $G(b^g[\Gamma\leftarrow\alpha])-G(b^g)$ equals $G_{\{\Gamma\}}(\alpha)-G_{\{\Gamma\}}(b^g_\Gamma)$, the product of the coefficient vector with $D^g_\Gamma(\alpha)$.
All these are zero, so $G_{\{\Gamma\}}=0$.

Step 4 (constant).
Finally $G=G_\emptyset$ is a constant, and $G(b^1)=0$.
\end{proof}

\begin{lemma}\label{app:PB2:allopen}
Fix a grouping and a pattern.
Suppose that, over an algebraically closed field $F$, each single, pair and triple matrix of the grid systems with this pattern has rank equal to its number of columns at some point of the parameter space.
Then there is a grid system with this pattern over $F$ whose nodes separate $J_3(X)$ to first order.
\end{lemma}

\begin{proof}
Each condition is a nonempty open subset of the parameter space, and there are finitely many of them.
The parameter space is irreducible, so they have a common point, and \cref{app:PB2:elim} applies there.
\end{proof}

\paragraph{The row for $e=3t+4$.}
Here the grouping is the trivial one: each chain is its own group, and $D^g_\Gamma$, $V_{\Gamma,m}$ are the vectors of values and derivatives of the local functions of one chain.

\begin{proposition}\label{app:PB2:sep1}
Let $t\ge0$, $e=3t+4$ and $c=2t+3$.
Let $X$ be the product of one block of type $4$ and $t$ blocks of type $3$, each block forming a group of its own.
Consider the grid systems in which the block of type $4$ has $3$, $3$, $2$ primary replacements in the grids $1$, $2$, $3$, each block of type $3$ has $2$, $2$, $1$, there are no further replacements, and all pairs of primary replacements of two distinct blocks are retained.
\begin{enumerate}[label=(\roman*)]
\item The product $X$ has $e$ coordinates and $c$ equations, and the grid systems have $n_2-1$ nodes.
\item Over every algebraically closed field there is such a grid system whose nodes separate $J_3(X)$ to first order, and there is a witness for $(e,c)$.
\end{enumerate}
\end{proposition}

\begin{proof}
(i) The block of type $4$ has $4$ coordinates and $3$ equations, and a block of type $3$ has $3$ and $2$.
So $e=4+3t$ and $c=3+2t$.
The selected monomials of degree at most two are the constant, the local functions of degree one or two of a single block, and the products of two local functions of degree one of two distinct blocks.
A block of type $4$ has $4+7=11$ local functions of degree one or two and $4$ of degree one, and a block of type $3$ has $3+4=7$ and $3$.
So
\[
n_2=1+11+7t+4\cdot3\,t+9\binom t2=12+19t+9\binom t2 .
\]
In each grid there is one baseline point.
The single nodes are $3+3+2=8$ for the block of type $4$ and $2+2+1=5$ for each block of type $3$.
The pair nodes are $3\cdot2+3\cdot2+2\cdot1=14$ for the block of type $4$ and a block of type $3$, and $2\cdot2+2\cdot2+1\cdot1=9$ for two blocks of type $3$.
So the number of nodes is
\[
3+8+5t+14t+9\binom t2=11+19t+9\binom t2=n_2-1 .
\]

(ii) The local matrices that occur are of six kinds: the single matrices of a block of type $4$ and of a block of type $3$, the pair matrices of a block of type $4$ and a block of type $3$ and of two blocks of type $3$, and the triple matrices of a block of type $4$ and two blocks of type $3$ and of three blocks of type $3$.
Their sizes are
\[
\begin{array}{lcccccc}
\toprule
\text{kind}&(4)&(3)&(4,3)&(3,3)&(4,3,3)&(3,3,3)\\
\midrule
\text{rows}&19&13&55&37&37&27\\
\text{columns}&19&11&49&33&36&27\\
\bottomrule
\end{array}
\]
For instance, the pair matrix of a block of type $4$ and a block of type $3$ has $14$ retained pairs with $1+1+1$ rows each, and $8+5$ rows from the single replacements, and its columns are the $4\cdot3+7\cdot3+4\cdot4=49$ pairs of local functions of total degree at most three.
By the computation described in \cref{app:PB2:cert1}, each of the six kinds has rank equal to its number of columns at some point of its parameter space, over an algebraic closure of every prime field.
A point over an algebraic closure of the prime field is a point over every algebraically closed field of the same characteristic.
For $t\le1$ only some of the six kinds occur, and the argument is the same.
By \cref{app:PB2:allopen} there is a grid system whose nodes separate $J_3(X)$ to first order, and by (i) and \cref{app:PB2:septowitness} there is a witness for $(e,c)$.
\end{proof}

\begin{remark}\label{app:PB2:cert1}
The six rank conditions used in \cref{app:PB2:sep1} are certified by the file
\begin{center}
\texttt{continuation\_round25\_grid\_certificates.json}
\end{center}
in the archive \texttt{29\_round25\_first\_gap\_sources}.
For each of the six kinds the file contains two rational configurations, that is, baselines and replacements in all three grids given by integers between $1$ and $19$, and for each configuration a set of rows of the local matrix that forms a square submatrix.
After the denominators of each selected row are cleared and each row is divided by the greatest common divisor of its entries, this submatrix has integer entries, and the file records its determinant, which is a nonzero integer.
It also records an integer $X_r$, the least common multiple of all the parameters, of all denominators of the entries of the matrix and of all the factors used to scale the selected rows.
Put $B_r=\lvert\det\rvert\cdot X_r$ for the two configurations $r=1,2$, and let $G$ be the greatest common divisor of $B_1$ and $B_2$.
If a prime $p$ does not divide $B_r$, then the configuration $r$ reduces modulo $p$ to a configuration over $\F_p$ with nonzero parameters at which the selected submatrix has a nonzero determinant; so the local matrix has full column rank over $\F_p$.
In characteristic zero either configuration serves.
The factorizations of $G$ are:
\[
\begin{array}{ll}
\toprule
\text{kind}&G\\
\midrule
(3)&2^{54}\,3^{31}\,5^{11}\,7\,19^{4}\\
(4)&2^{150}\,3^{62}\,5^{32}\,7^{13}\,11^{6}\,13^{7}\\
(3,3)&2^{153}\,3^{98}\,5^{41}\,7^{13}\,11\,17\\
(4,3)&2^{251}\,3^{141}\,5^{50}\,7^{43}\,11^{13}\,13^{6}\,17^{24}\,19^{4}\\
(3,3,3)&2^{120}\,3^{41}\,5^{7}\,7^{14}\,11\,13^{3}\,17^{5}\,53\\
(4,3,3)&2^{166}\,3^{40}\,5^{26}\,7^{21}\,11^{8}\,13\,17\,19\,29\\
\bottomrule
\end{array}
\]
For each prime factor $p$ of $G$ the file contains a configuration over $\F_p$, or over a field $\F_{p^k}$ given by a monic irreducible polynomial of degree $k$ over $\F_p$, at which the local matrix has full column rank, as computed by exact elimination in that field.
The degree $k$ is $5$, $3$, $2$, $2$ for $p=2,3,5,7$, it is $2$ for $p=11,13$, and it is $1$ for the larger primes.
The program \texttt{continuation\_round25\_grid\_certificates.py} rebuilds every matrix from the parametrizations of the chains, recomputes the determinants, the integers $X_r$, the greatest common divisors and their factorizations, and the ranks over the finite fields.
The computation establishes the six rank conditions over an algebraic closure of every prime field, and nothing more: it does not certify the rank of any particular grid system in a larger dimension, which follows from \cref{app:PB2:elim,app:PB2:allopen}.
\end{remark}

\paragraph{The row for $e=3t+5$.}
For $e=3t+5$ the special chain is the block of type $5$, which has five coordinates and four equations.
If the blocks of type $3$ were taken one by one with the patterns of \cref{app:PB2:sep1}, the pairs of the special block with the other blocks would need more nodes than are available.
The remedy is to group the blocks of type $3$ in twos and threes.
A group of $b$ blocks of type $3$ is called a macro-block of size $b$.
It has $b$ parameters, $3b$ local functions of degree one, and
\[
4b+9\binom b2\ \text{of degree two},\qquad\text{so}\qquad 7b+9\binom b2\ \text{of degree one or two};
\]
indeed a local function of degree two of a macro-block is either a local function of degree two of one of its blocks or a product of local functions of degree one of two of its blocks.
The numbers $7b+9\binom b2$ are $7$, $23$, $48$ for $b=1,2,3$, and the numbers of local functions of positive degree are $11$, $55$, $159$.
A replacement of a macro-block is an arbitrary point of its torus.
A macro-block of size $b$ saves more single nodes, relative to its number of local functions of degree one or two, than $b$ separate blocks of type $3$ would, and this pays for its pairs with the special block.
Every integer $t\ge2$ can be written as $t=2\nu_2+3\nu_3$ with integers $\nu_2,\nu_3\ge0$.

\begin{proposition}\label{app:PB2:sep2}
Let $t\ge0$, $e=3t+5$ and $c=2t+4$.
Let $X$ be the product of one block of type $5$ and $t$ blocks of type $3$.
The block of type $5$ forms a group of its own.
If $t=1$ the block of type $3$ forms a macro-block of size one, and if $t\ge2$ the blocks of type $3$ are grouped into $\nu_2$ macro-blocks of size two and $\nu_3$ macro-blocks of size three, where $t=2\nu_2+3\nu_3$.
Consider the grid systems with the following pattern.
\begin{itemize}
\item The block of type $5$ has $4$, $4$, $2$ primary replacements in the grids $1$, $2$, $3$, and $4$ further replacements in grid $1$.
\item A macro-block of size $b$ has $2b$, $2b$, $b$ primary replacements in the grids $1$, $2$, $3$, and $0$, $7$, $23$ further replacements in grid $1$ for $b=1,2,3$.
\item The further replacements belong to grid $1$ only.
All pairs of primary replacements of two distinct groups are retained, except that for $t=1$ the pair formed by the last primary replacements of the two groups in grid $3$ is not retained.
\end{itemize}
Then:
\begin{enumerate}[label=(\roman*)]
\item the product $X$ has $e$ coordinates and $c$ equations, and the number of nodes is $n_2$ for $t\le1$ and $n_2-\nu_3$ for $t\ge2$;
\item over every algebraically closed field there is such a grid system whose nodes separate $J_3(X)$ to first order, and there is a witness for $(e,c)$.
\end{enumerate}
\end{proposition}

Before the proof we reduce the triple matrices of macro-blocks to triple matrices of single blocks.

\begin{lemma}\label{app:PB2:macro}
Let $F$ be an algebraically closed field.
Suppose that the triple matrix of three blocks of type $3$, each a group of its own with $2$, $2$, $1$ primary replacements and all pairs retained, and the triple matrix of a block of type $5$ with $4$, $4$, $2$ primary replacements and two blocks of type $3$ with $2$, $2$, $1$, all pairs retained, each have full column rank at some point of their parameter spaces over $F$.
Then, for every three distinct groups $\Gamma_1,\Gamma_2,\Gamma_3$ of \cref{app:PB2:sep2} with $t\ge2$, the triple matrix of $\Gamma_1,\Gamma_2,\Gamma_3$ has full column rank at some point of its parameter space over $F$.
\end{lemma}

\begin{proof}
At most one of the three groups is the block of type $5$; the others are macro-blocks.
The local functions of degree one of a macro-block are the local functions of degree one of its blocks of type $3$, each a function of the parameter of its own block.
We choose a special point of the parameter space.
For each macro-block $\Gamma$ of size $b$ and each grid $g$ we let each primary replacement change the parameter of exactly one block $\mu$ of $\Gamma$ and keep the baseline values of the parameters of the other blocks of $\Gamma$: in the grids $1$ and $2$ two replacements change each block, and in grid $3$ one replacement changes each block.
The values of the changed parameters, and the baselines, remain free.

At such a point, if $\alpha$ is a primary replacement of $\Gamma$ that changes the block $\mu$, the vector $D^{g,1}_\Gamma(\alpha)$ vanishes outside the local functions of degree one of $\mu$.
For a block $\mu''$ of $\Gamma''$ the vector $V^1_{\Gamma'',\mu''}$ vanishes outside the local functions of degree one of $\mu''$.
Hence every row of the triple matrix is supported on the columns $(f_1,f_2,f_3)$ in which each $f_i$ is a function of one prescribed block $\mu_i$ of $\Gamma_i$, the block of type $5$ counting as its own block.
Partition the columns according to the triple $(\mu_1,\mu_2,\mu_3)$ and the rows in the same way.
The matrix becomes block diagonal.
The diagonal block of $(\mu_1,\mu_2,\mu_3)$ has the rows indexed by a grid $g$, a choice of $\Gamma''$, a pair of primary replacements that change $\mu$ and $\mu'$ in the other two groups, and the derivative with respect to the parameter of $\mu''$.
These are exactly the rows of the triple matrix of the three blocks $\mu_1,\mu_2,\mu_3$, each regarded as a group of its own, with the baselines and replacements just chosen.
So the diagonal block is a triple matrix of one of the two kinds in the statement, in the parameters of $\mu_1,\mu_2,\mu_3$.
Each diagonal block has full column rank on a nonempty open subset of the parameters of its three blocks, by hypothesis, and the parameters of all the blocks form an irreducible space.
So there is a common point at which all diagonal blocks have full column rank, and the triple matrix of $\Gamma_1,\Gamma_2,\Gamma_3$ has full column rank there.
\end{proof}

This special point is used only to show that the open condition for the triple matrix of macro-blocks is not empty.
The grid systems eventually chosen are general points of the parameter space.

\begin{proof}[Proof of \cref{app:PB2:sep2}]
(i) The block of type $5$ has $5$ coordinates and $4$ equations, and $t$ blocks of type $3$ have $3t$ and $2t$.
So $e=5+3t$ and $c=4+2t$.
The block of type $5$ has $5+11=16$ local functions of degree one or two, $5$ of them of degree one.
For a grouping into groups $\Gamma$ we have
\[
n_2=1+\sum_\Gamma\ell_\Gamma+\sum_{\{\Gamma,\Gamma'\}}a_\Gamma a_{\Gamma'},
\]
where $\ell_\Gamma$ is the number of local functions of degree one or two of $\Gamma$ and $a_\Gamma$ the number of those of degree one, and the second sum is over the pairs of distinct groups.
The number of nodes is $3$ plus the number of single nodes plus the number of pair nodes.
The block of type $5$ has $4+4+2+4=14$ single nodes, which is $\ell=16$ minus two.
A macro-block of size $b$ has $5b+f_b$ single nodes, with $f_1=0$, $f_2=7$, $f_3=23$; these numbers are $5$, $17$, $38$, which is $\ell_\Gamma$ minus $2$, $6$, $10$.
For two macro-blocks of sizes $b,b'$ there are $2b\cdot2b'+2b\cdot2b'+b\,b'=9bb'$ pair nodes, which is $a_\Gamma a_{\Gamma'}$.
For the block of type $5$ and a macro-block of size $b$ there are $4\cdot2b+4\cdot2b+2b=18b$ pair nodes, which is $a_\Gamma a_{\Gamma'}+3b$, before the omission for $t=1$.
Comparing term by term, the number of nodes minus $n_2$ is
\[
(3-1)-2+\sum_{\text{macro-blocks}}\bigl(3b-(\ell_\Gamma-5b-f_b)\bigr),
\]
and the summand is $3-2=1$, $6-6=0$, $9-10=-1$ for $b=1,2,3$.
For $t=0$ there are no macro-blocks and the number of nodes is $3+14=17=n_2$.
For $t=1$ the omitted pair node compensates the summand $1$, and the number of nodes is $n_2=39$.
For $t\ge2$ the number of nodes is $n_2-\nu_3$.

(ii) The local matrices that occur are of the following kinds:
the single matrices of the block of type $5$ and of macro-blocks of sizes $1$, $2$, $3$;
the pair matrices of the block of type $5$ with a macro-block of size $1$ (with the omitted pair), $2$ or $3$, and of two macro-blocks of sizes $(2,2)$, $(3,2)$ or $(3,3)$;
and the triple matrices of three groups.
A macro-block of size one is a block of type $3$ with $2$, $2$, $1$ primary replacements and no further replacement, so its single matrix is the single matrix of kind $(3)$ of \cref{app:PB2:sep1}.
The sizes of the other single and pair matrices are
\[
\begin{array}{lcccccccccc}
\toprule
\text{kind}&5&2&3&(5,1)&(5,2)&(5,3)&(2,2)&(3,2)&(3,3)\\
\midrule
\text{rows}&31&57&161&70&189&350&248&451&795\\
\text{columns}&31&55&159&68&181&339&240&441&783\\
\bottomrule
\end{array}
\]
Here a kind $b$ or $(b,b')$ refers to macro-blocks of these sizes and $5$ to the block of type $5$.
The rows of a pair matrix are $1+\lvert\Gamma\rvert+\lvert\Gamma'\rvert$ for each retained pair, where $\lvert\Gamma\rvert$ is the number of parameters of $\Gamma$, and $\lvert\Gamma'\rvert$ for each single replacement of $\Gamma$ and $\lvert\Gamma\rvert$ for each single replacement of $\Gamma'$.
For instance, for $(5,2)$ there are $36$ retained pairs, $14$ single replacements of the block of type $5$ and $17$ of the macro-block, which gives $36\cdot4+14\cdot2+17\cdot1=189$ rows; the columns are $5\cdot6+11\cdot6+5\cdot17=181$ pairs of local functions.
Each of these nine kinds has full column rank at some point over an algebraic closure of every prime field, by the computation described in \cref{app:PB2:cert2}, and so has the single matrix of kind $(3)$, by \cref{app:PB2:cert1}.
For the triple matrices we use \cref{app:PB2:macro}.
Its first hypothesis is the triple matrix of kind $(3,3,3)$ of \cref{app:PB2:sep1}, certified in \cref{app:PB2:cert1}.
Its second hypothesis concerns a matrix with $45$ rows and $45$ columns: the columns are the $5\cdot3\cdot3$ triples of local functions of degree one, and the rows are $9$ with the block of type $5$ as $\Gamma''$ and $18$ for each of the two other choices.
It is certified in \cref{app:PB2:cert2}.
For $t\le1$ there are no triples, and for $t=0$ only the single matrix of the block of type $5$ occurs.
By \cref{app:PB2:allopen} there is a grid system whose nodes separate $J_3(X)$ to first order, and by (i) and \cref{app:PB2:septowitness} there is a witness for $(e,c)$.
\end{proof}

\begin{remark}\label{app:PB2:cert2}
The ten rank conditions used in \cref{app:PB2:sep2}, that is, the nine kinds of the table and the triple matrix of the block of type $5$ with two blocks of type $3$, are certified by the following ten files in the archive \texttt{29\_round28\_first\_gap\_sources}, listed with their kinds:
\begin{center}
\begin{tabular}{@{}ll@{}}
$5$&\texttt{continuation\_round28\_newcert\_S.json}\\
$2$&\texttt{continuation\_round28\_newcert\_2.json}\\
$3$&\texttt{continuation\_round28\_cert\_3.json}\\
$(5,1)$&\texttt{continuation\_round28\_newcert\_S\_1\_omit.json}\\
$(5,2)$&\texttt{continuation\_round28\_newcert\_S\_2.json}\\
$(5,3)$&\texttt{continuation\_round28\_newcert\_S\_3.json}\\
$(2,2)$&\texttt{continuation\_round28\_newcert\_2\_2.json}\\
$(3,2)$&\texttt{continuation\_round28\_newcert\_3\_2.json}\\
$(3,3)$&\texttt{continuation\_round28\_cert\_3\_3.json}\\
$(5,1,1)$&\texttt{continuation\_round28\_newcert\_S\_1\_1.json}
\end{tabular}
\end{center}
The files are organized as in \cref{app:PB2:cert1}, with one difference: after the rows of the selected square submatrix are scaled to integers without common divisor, its columns are also divided by the greatest common divisors of their entries, and these factors enter the integer $X_r$.
The configurations have integer parameters; those of the block of type $5$ lie between $1$ and $23$ and those of the macro-blocks between $1$ and $7$.
The factorizations of the greatest common divisors $G$ of the two integers $B_1,B_2$ are:
\[
\begin{array}{ll}
\toprule
\text{kind}&G\\
\midrule
5&2^{339}\,3^{186}\,5^{90}\,7^{47}\,11^{24}\,13^{18}\,17^{15}\,19^{7}\\
2&2^{199}\,3^{106}\,5^{38}\,7^{17}\\
3&2^{528}\,3^{259}\,5^{130}\,7^{61}\\
(5,1)&2^{377}\,3^{248}\,5^{78}\,7^{69}\,11^{27}\,13^{16}\,17^{4}\,23^{2}\\
(5,2)&2^{1002}\,3^{592}\,5^{181}\,7^{175}\,11^{48}\,13^{16}\,17\,19^{19}\\
(5,3)&2^{1877}\,3^{933}\,5^{399}\,7^{229}\,11^{59}\,13^{69}\,17^{31}\,19^{36}\,23^{4}\,263\\
(2,2)&2^{714}\,3^{407}\,5^{138}\,7^{47}\,11^{2}\,13^{2}\,17\,23^{2}\\
(3,2)&2^{1368}\,3^{661}\,5^{300}\,7^{242}\,11^{2}\,13\,17^{2}\,19^{5}\,37\,43^{3}\,53\,1847^{3}\\
(3,3)&2^{2586}\,3^{1142}\,5^{1032}\,7^{218}\,11^{9}\,13^{6}\,19^{9}\,163^{3}\\
(5,1,1)&2^{107}\,3^{82}\,5^{44}\,7^{29}\,11\,13^{2}\,17^{2}\,19^{5}\,23\\
\bottomrule
\end{array}
\]
For each prime factor of each $G$ the file contains a configuration over a finite field of that characteristic, of degree at most $5$ over the prime field, at which the matrix has full column rank by exact elimination.
The program \texttt{continuation\_round28\_macro\_certificates.py}, with the option \texttt{--verify}, rebuilds each matrix from the parametrizations of the chains, recomputes the determinants with an exact integer routine, the integers $X_r$, the greatest common divisors, their factorizations and the finite ranks.
The archive contains the outputs of this verification for all ten systems; for five of them, the single matrices of kinds $5$, $2$, $3$, the matrix $(5,1)$ and the triple matrix $(5,1,1)$, the determinants were also computed with a second exact routine, based on fraction-free elimination.
The computation establishes the ten rank conditions over an algebraic closure of every prime field.
\end{remark}

\begin{proof}[Proof of \cref{app:PB2:rows}]
Let first $e=3t+4$ with $t\ge0$.
Then $\lfloor2e/3\rfloor=2t+2$, so $c=2t+3$, and $c\le e-1$.
By \cref{app:PB2:sep1} there is a witness for $(e,c)$ over an algebraic closure of every prime field, and \cref{app:PB2:criterion}, case (i), gives the positive conclusions, since $e\ge4$.
Let next $e=3t+5$ with $t\ge0$.
Then $\lfloor2e/3\rfloor=2t+3$, so $c=2t+4\le e-1$, and the same argument applies with \cref{app:PB2:sep2}.

It remains to treat $e=2$, where $c=2$ and $h=1$.
The laws of type $(1,2,1,1)$ have length $5$.
By \cref{src:4.3} every finite free algebra of rank at most seven over a nonzero ring has optimal multiplication rate, since the condition on its fibers is automatic for these ranks; this gives statements (a) and (b) of \cref{app:PB2:concl}.
Statement (c) holds because every algebra of length at most seven over an algebraically closed field is smoothable, by \cref{src:A.2}.
\end{proof}

\subsubsection{The seventeen additional pairs}\label{sec:app:PB2:pairsec}

We turn to part (v) of \cref{src:15.2}.
For each of the seventeen pairs of \cref{tab:S08:one-top-pairs} we give a witness in the sense of \cref{app:PB2:witness} over an algebraic closure of every prime field, and \cref{app:PB2:criterion} does the rest.
The witnesses are found by computation, and their correctness is certified by exact arithmetic: integer determinants for all but finitely many characteristics, and ranks over explicit finite fields for the remaining ones.
Two kinds of varieties are used.
For six pairs the points lie on a product of full chains of lengths up to eight.
For the other eleven they lie on a product of lines and pairs of points, $\A^{e-c}\times\{0,1\}^c$, or, in characteristic two for three of the pairs, on a product of hyperbolas and pairs of points.
The second kind gives points with small integer coordinates and much smaller integers in the certificates.

\begin{theorem}\label{app:PB2:pairs}
For each of the seventeen pairs $(e,c)$ of \cref{tab:S08:one-top-pairs},
\begin{gather*}
(5,5),\quad(6,5),\quad(6,6),\quad(7,6),\quad(7,7),\quad(8,7),\quad(9,7),\quad(9,8),\quad(10,8),\\
(11,9),\quad(12,9),\quad(12,10),\quad(13,10),\quad(14,11),\quad(15,11),\quad(15,12),\quad(16,12),
\end{gather*}
the positive conclusions hold at $(e,c)$, in the sense of \cref{app:PB2:concl}, over all rings and in every characteristic.
For each pair, \cref{tab:PB2:pairs} names the variety that carries the witnesses, and \cref{app:PB2:six,app:PB2:twelve} with \cref{app:PB2:cert3,app:PB2:cert4} give the certificates.
\end{theorem}

\begin{table}[ht]
\centering
\small
\caption{The seventeen additional pairs. For each pair: the variety of the witnesses (lengths of full chains, or a product of lines and pairs of points); the number $n$ of points; the number $n_3$ of rows of the joint differential; the number $n(1+e-c)$ of its columns of values and tangents and the total number $n(1+e-c)+c(e+1)$ of its columns; the number of rational configurations in the certificate and of primes that need a separate witness; and the pairs from which a second proof follows (\cref{app:PB2:second}).}\label{tab:PB2:pairs}
\begin{tabular}{@{}cllrrrrcc@{}}
\toprule
$(e,c)$&variety&second proof&$n$&$n_3$&$n(1+e-c)$&all&conf.&primes\\
\midrule
$(5,5)$&$\{0,1\}^5$&&$17$&$26$&$17$&$47$&$2$&$1$\\
$(6,5)$&chain $6$&from $(6,6)$, partly&$24$&$49$&$48$&$83$&$2$&$15$\\
$(6,6)$&$\{0,1\}^6$&&$23$&$42$&$23$&$65$&$2$&$2$\\
$(7,6)$&chain $7$&from $(7,7)$, partly&$31$&$72$&$62$&$110$&$2$&$16$\\
$(7,7)$&$\{0,1\}^7$&&$30$&$64$&$30$&$86$&$2$&$2$\\
$(8,7)$&chain $8$&&$39$&$102$&$78$&$141$&$2$&$19$\\
$(9,7)$&chains $6,3$&from $(9,8)$&$49$&$150$&$147$&$217$&$2$&$19$\\
$(9,8)$&$\A^1\times\{0,1\}^8$&&$48$&$140$&$96$&$176$&$2$&$14$\\
$(10,8)$&chains $7,3$&&$59$&$198$&$177$&$265$&$2$&$21$\\
$(11,9)$&$\A^2\times\{0,1\}^9$&&$70$&$256$&$210$&$318$&$2$&$23$\\
$(12,9)$&chains $6,3,3$&from $(12,10)$&$83$&$338$&$332$&$449$&$3$&$21$\\
$(12,10)$&$\A^2\times\{0,1\}^{10}$&&$82$&$325$&$246$&$376$&$2$&$22$\\
$(13,10)$&$\A^3\times\{0,1\}^{10}$&&$96$&$420$&$384$&$524$&$3$&$17$\\
$(14,11)$&$\A^3\times\{0,1\}^{11}$&&$110$&$515$&$440$&$605$&$3$&$18$\\
$(15,11)$&$\A^4\times\{0,1\}^{11}$&from $(15,12)$&$126$&$640$&$630$&$806$&$3$&$22$\\
$(15,12)$&$\A^3\times\{0,1\}^{12}$&&$125$&$624$&$500$&$692$&$3$&$24$\\
$(16,12)$&$\A^4\times\{0,1\}^{12}$&&$142$&$765$&$710$&$914$&$3$&$26$\\
\bottomrule
\end{tabular}
\end{table}

\begin{remark}\label{app:PB2:count}
The third group of columns of the joint differential, which comes from moving the terms of degree at most one of the quadrics, cannot be dispensed with at these pairs.
Without it the joint differential has $n(1+e-c)$ columns, and the table shows that this number is smaller than $n_3$ for each of the seventeen pairs.
So at these pairs the first two groups of columns alone never have rank $n_3$, whatever the variety cut out by $c$ quadrics and whatever the points; condition (d) of \cref{app:PB2:witness} can hold only because of the third group.
For the pairs with $e=3u$ and $c=2u+1=2e/3+1$ this is an identity.
Direct expansion gives
\[
u\,n_2-n_3=-\frac{u(u+1)}2,\qquad\text{hence}\qquad u\,n-n_3=-\frac{u(u-1)}2<0\quad\text{for }u\ge2,
\]
where $u=1+e-c$ is the number of columns of the first two groups that belong to one point: one value and $e-c$ tangent derivatives.
In particular $n_2$ points of a fixed variety of dimension $e-c=u-1$ never separate the functions of degree at most three to first order when $e=3u$ and $c=2u+1$, since the values and first derivatives at $n_2$ points are only $u\,n_2<n_3$ conditions.
This is why the construction used for \cref{app:PB2:rows} has no analogue for $e$ divisible by three.
It is a limit of this kind of construction, not a statement about smoothability or about multiplication rank.
\end{remark}

\paragraph{Products of full chains.}
On products of chains the columns of the joint differential can be written down explicitly.
On such a product the vectors $\mathbf t_i(\xi)$ and $\mathbf n_a(\xi)$ of \cref{sec:app:PB2:witness} are supported on one chain, by \cref{app:PB2:graphwitness}, and on a chain they are given by the following recursions.

\begin{lemma}\label{app:PB2:chaincols}
Consider a chain of length $a$ with lower terms $\epsilon_j$, and a point $\xi$ of it with parameter $s$.
Number its equations \eqref{eq:PB2:chain} as $0,1,\dots,a-2$, the equation $w_jz=w_{\pi(j)}^2+\epsilon_jw_{\pi(j)}$ having the number $j-1$.
\begin{enumerate}[label=(\roman*)]
\item The tangent vector $\mathbf t=\mathbf t_x(\xi)$ has the coordinates
\[
\mathbf t(x)=1,\qquad\mathbf t(z)=-s^{-2},\qquad\mathbf t(w_j)=w_{\pi(j)}^2+\epsilon_jw_{\pi(j)}+s\,\bigl(2w_{\pi(j)}+\epsilon_j\bigr)\,\mathbf t(w_{\pi(j)}).
\]
\item For the equation with the number $l$, the vector $\mathbf n=\mathbf n_l(\xi)$ has the coordinates
\[
\mathbf n(x)=0,\qquad\mathbf n(z)=-\frac{\delta_{l0}}{x},\qquad
\mathbf n(w_j)=\frac{-\delta_{l,j-1}-w_j\,\mathbf n(z)+\bigl(2w_{\pi(j)}+\epsilon_j\bigr)\,\mathbf n(w_{\pi(j)})}{z}.
\]
\end{enumerate}
Here all coordinates are evaluated at $\xi$, the recursions run over $j=2,\dots,a-1$, and $\mathbf t(w_{\pi(2)})=\mathbf t(x)$, $\mathbf n(w_{\pi(2)})=\mathbf n(x)$.
\end{lemma}

\begin{proof}
(i) is the derivative of the parametrization \eqref{eq:PB2:param} with respect to $s$, by \cref{app:PB2:graphwitness}.
(ii) By definition $\mathbf n$ has the coordinate $x$ equal to zero, and the derivative of the equation with the number $l'$ in the direction $\mathbf n$ is $-\delta_{ll'}$.
For the equation $xz-1$ this derivative is $z\,\mathbf n(x)+x\,\mathbf n(z)=x\,\mathbf n(z)$.
For the equation $w_jz-w_{\pi(j)}^2-\epsilon_jw_{\pi(j)}$ it is $z\,\mathbf n(w_j)+w_j\,\mathbf n(z)-(2w_{\pi(j)}+\epsilon_j)\,\mathbf n(w_{\pi(j)})$.
Setting these equal to $-\delta_{l0}$ and $-\delta_{l,j-1}$ and solving gives the formulas.
\end{proof}

The entries of the joint differential are now explicit.
For a selected monomial $m$, the entry in the column \eqref{eq:PB2:colV} of the point $\xi_j$ is $m(\xi_j)$; in the column \eqref{eq:PB2:colT} of a chain it is $\omega_j$ times the derivative of $m(\xi_j)$ with respect to the parameter of that chain; and in the column \eqref{eq:PB2:colA} of an equation $l$ of a chain and of a monomial $u\in\{1,x_1,\dots,x_e\}$ it is
\[
\sum_{j=1}^n\omega_j\,u(\xi_j)\sum_k\mathbf n_l(\xi_j)_k\,\frac{\partial m}{\partial x_k}(\xi_j),
\]
the inner sum running over the coordinates $x_k$ of that chain.
No division by $2$ or $3$ occurs, and the entries are Laurent polynomials with integer coefficients in the parameters and polynomials in the weights.

\begin{proposition}\label{app:PB2:six}
For each of the six pairs
\[
(6,5),\quad(7,6),\quad(8,7),\quad(9,7),\quad(10,8),\quad(12,9),
\]
let $X$ be the product of full chains of the lengths
\[
6;\quad 7;\quad 8;\quad 6,3;\quad 7,3;\quad 6,3,3
\]
respectively.
Over an algebraic closure of every prime field there are points $\xi_1,\dots,\xi_n$ of $X$ that form a witness for $(e,c)$, with the choices of \cref{app:PB2:graphwitness}.
\end{proposition}

\begin{proof}
A product of full chains of lengths $a_1,\dots,a_b$ has $e=\sum_ia_i$ coordinates and $c=\sum_i(a_i-1)=e-b$ equations, which gives the six pairs.
By \cref{app:PB2:graphwitness} it suffices to give points that satisfy conditions (c) and (d) of \cref{app:PB2:witness}.
They are given in the certificate described in \cref{app:PB2:cert3}.
For every characteristic $p$ that does not divide the integer $G$ of that remark, the reduction modulo $p$ of one of the rational configurations is such a set of points over $\F_p$, and in characteristic zero any of them is.
For the primes dividing $G$ the certificate gives configurations over finite fields of characteristic $p$.
\end{proof}

\begin{remark}\label{app:PB2:cert3}
The certificates for \cref{app:PB2:six} are the following six files in the archive \texttt{29\_round29\_augmented\_finite\_sources}, listed with their pairs:
\begin{center}
\begin{tabular}{@{}ll@{}}
$(6,5)$&\texttt{continuation\_round29\_cert\_6.json}\\
$(7,6)$&\texttt{continuation\_round29\_cert\_7.json}\\
$(8,7)$&\texttt{continuation\_round29\_cert\_8.json}\\
$(9,7)$&\texttt{continuation\_round29\_cert\_6\_3.json}\\
$(10,8)$&\texttt{continuation\_round29\_cert\_7\_3.json}\\
$(12,9)$&\texttt{continuation\_round29\_cert\_6\_3\_3.json}
\end{tabular}
\end{center}
Each file contains two or three rational configurations, given by the integer parameters, between $1$ and $47$, of the $n_2$ base points and of the extra point.
For each configuration it gives a set of $n_3$ columns of the joint differential, built with the weights normalized by $\omega_n=1$ and with the selected monomials of \cref{app:PB2:chain} in the order fixed there.
Each selected column is multiplied by the least common multiple of the denominators of its entries and divided by the greatest common divisor of the results, and then each row of the square matrix so obtained is divided by the greatest common divisor of its entries.
The file records the determinant of the resulting integer matrix, which is not zero, and an integer $X_r$: the least common multiple of the parameters, of the denominators of the inverse of the lower evaluation matrix and of the weights, and of all the factors used in the scaling.
If a prime $p$ does not divide $B_r=\lvert\det\rvert\cdot X_r$, the configuration reduces modulo $p$ to points of $X$ over $\F_p$ with nonzero parameters, at which the lower evaluation matrix is invertible, the weights are defined, and the selected columns of the joint differential have a nonzero determinant.
The primes dividing the greatest common divisor $G$ of the integers $B_r$ are:
\[
\begin{array}{ll}
\toprule
(e,c)&\text{primes dividing }G\\
\midrule
(6,5)&2,3,5,7,11,13,17,19,23,29,31,37,43,47,71\\
(7,6)&2,3,5,7,11,13,17,19,23,29,31,37,41,47,181,461\\
(8,7)&2,3,5,7,11,13,17,19,23,29,31,37,41,43,47,59,67,131,1669\\
(9,7)&2,3,5,7,11,13,17,19,23,29,31,37,43,47,83,89,101,107,139\\
(10,8)&2,3,5,7,11,13,17,19,23,29,31,37,43,53,71,79,83,113,131,167,5441\\
(12,9)&2,3,5,7,11,13,17,19,23,29,31,37,41,43,47,53,59,67,71,83,103\\
\bottomrule
\end{array}
\]
The files also record the complete factorizations of $G$.
For each of these primes the file contains $n$ points of $X$ over $\F_p$ or over $\F_{p^k}$, where $\F_{p^k}$ is given by a monic irreducible polynomial of degree $k\le6$ over $\F_p$, and the rank $n_3$ of the joint differential at these points, computed by exact elimination in that field; the lower evaluation matrix at the base points is invertible there.
The program \texttt{continuation\_round29\_chain\_certificates.py}, with the option \texttt{--verify}, rebuilds the joint differentials from the parametrizations of the chains and \cref{app:PB2:chaincols}, recomputes the determinants, the integers $X_r$, the greatest common divisors and their factorizations, checks the irreducibility of the polynomials and recomputes the finite ranks.
The archive contains the outputs of this verification for all six files; for the pairs $(6,5)$, $(9,7)$ and $(7,6)$ the determinants were also computed with a second exact routine.
The computation establishes the existence of witnesses for these six pairs, over an algebraic closure of every prime field, and for no other pair.
\end{remark}

\paragraph{Products of lines and pairs of points.}
Let $b=e-c$ and let $X=\A^b\times\{0,1\}^c$ be the product of $b$ blocks of type $1$, with coordinates $v_1,\dots,v_b$, and $c$ blocks of type $0$, with coordinates $y_1,\dots,y_c$.
Its selected monomials are the monomials of degree at most three in which no $y_a$ occurs with an exponent larger than one.
By \cref{app:PB2:graphwitness} the tangent vector of the coordinate $v_i$ is the unit vector of $v_i$, and the vector $\mathbf n_a$ of the equation $y_a^2=y_a$ is $1-2y_a$ times the unit vector of $y_a$.
So the columns of the joint differential at points $\xi_1,\dots,\xi_n$ with weights $\omega_j$ are
\[
m(\xi_j),\qquad\omega_j\,\frac{\partial m}{\partial v_i}(\xi_j),\qquad\sum_{j=1}^n\omega_j\,u(\xi_j)\bigl(1-2\,y_a(\xi_j)\bigr)\frac{\partial m}{\partial y_a}(\xi_j),
\]
for $1\le j\le n$, $1\le i\le b$, $1\le a\le c$ and $u\in\{1,v_1,\dots,v_b,y_1,\dots,y_c\}$.
When $c=e$ there are no lines, $X$ is a finite set of $2^e$ points, and the second group of columns is empty.
The proof of \cref{app:PB2:gradedrate} uses neither the irreducibility nor the dimension of $X$, so this case is allowed.
For three pairs a different variety is used in characteristic two: the product of $b$ hyperbolas $x_iz_i=1$ and $e-2b$ blocks of type $0$, which also has $e$ coordinates and $c$ equations.

\begin{proposition}\label{app:PB2:twelve}
Let $(e,c)$ be one of the eleven pairs
\[
(5,5),\ (6,6),\ (7,7),\ (9,8),\ (11,9),\ (12,10),\ (13,10),\ (14,11),\ (15,11),\ (15,12),\ (16,12),
\]
or the pair $(11,8)$, and let $b=e-c$.
Over an algebraic closure of every prime field there are points $\xi_1,\dots,\xi_n$ of $\A^b\times\{0,1\}^c$ that form a witness for $(e,c)$, with the choices of \cref{app:PB2:graphwitness}, except in characteristic two for the pairs $(14,11)$, $(15,12)$ and $(16,12)$.
For these three pairs in characteristic two there are such points on the product of $b$ hyperbolas and $e-2b$ blocks of type $0$.
\end{proposition}

\begin{proof}
By \cref{app:PB2:graphwitness} it suffices to give points that satisfy conditions (c) and (d) of \cref{app:PB2:witness}.
They are given in the certificate described in \cref{app:PB2:cert4}, in the same way as in the proof of \cref{app:PB2:six}.
\end{proof}

The smallest case shows what such a witness looks like.

\begin{example}\label{app:PB2:fivefive}
Let $(e,c)=(5,5)$.
Here $X=\{0,1\}^5$ has $32$ points, $n_2=16$, $n=17$ and $n_3=26$.
The selected monomials are the $26$ monomials of degree at most three in $y_1,\dots,y_5$ without repeated variables, and those of degree at most two are $16$ of them.
The joint differential has $26$ rows and $17+5\cdot6=47$ columns.
The first rational configuration of the certificate consists of the following points, each written as the string $y_1y_2y_3y_4y_5$, with the weights written below them:
\[
\begin{array}{*{9}{c}}
00110&10001&11111&10111&00111&01000&00100&01111&11011\\
-1&0&0&-1&3&0&1&-1&0\\[6pt]
00011&00101&00010&11000&10010&11101&01010&00001\\
-1&-2&-1&-1&1&1&1&1
\end{array}
\]
The last point is the extra point $\xi_{17}$.
The evaluation matrix of the $16$ monomials of degree at most two at the first $16$ points has determinant $\pm1$, and the weights annihilate these monomials.
The $17$ columns of values, together with the nine columns of the third group with
\[
(a,u)=(1,1),\ (1,y_2),\ (1,y_3),\ (1,y_4),\ (1,y_5),\ (2,1),\ (2,y_3),\ (2,y_4),\ (3,1),
\]
form a square matrix of size $26$ with determinant $\pm16$.
So these points are a witness over every field of characteristic different from two.
In characteristic two the certificate gives the points
\begin{gather*}
01011,\ 01100,\ 00111,\ 10101,\ 10010,\ 01101,\ 10001,\ 11010,\\
10100,\ 01110,\ 10111,\ 11001,\ 11110,\ 11000,\ 01001,\ 10110
\end{gather*}
and the extra point $00100$, at which the lower evaluation matrix is invertible over $\F_2$ and the joint differential has rank $26$ over $\F_2$.
\end{example}

\begin{remark}\label{app:PB2:cert4}
The certificates for \cref{app:PB2:twelve} are the following twelve files in the archive \texttt{29\_round34\_boolean\_gap\_sources}, listed with their pairs:
\begin{center}
\begin{tabular}{@{}ll@{}}
$(5,5)$&\texttt{continuation\_round34\_cert\_5\_0.json}\\
$(6,6)$&\texttt{continuation\_round34\_cert\_6\_0.json}\\
$(7,7)$&\texttt{continuation\_round34\_cert\_7\_0.json}\\
$(9,8)$&\texttt{continuation\_round34\_cert\_9\_1.json}\\
$(11,9)$&\texttt{continuation\_round34\_cert\_11\_2.json}\\
$(12,10)$&\texttt{continuation\_round34\_cert\_12\_2.json}\\
$(13,10)$&\texttt{continuation\_round34\_cert\_13\_3.json}\\
$(14,11)$&\texttt{continuation\_round34\_cert\_14\_3.json}\\
$(15,11)$&\texttt{continuation\_round34\_cert\_15\_4.json}\\
$(15,12)$&\texttt{continuation\_round34\_cert\_15\_3\_retry.json}\\
$(16,12)$&\texttt{continuation\_round34\_cert\_16\_4.json}\\
$(11,8)$&\texttt{continuation\_round34\_cert\_11\_3.json}
\end{tabular}
\end{center}
In each name the two numbers are $e$ and $b=e-c$.
Each file contains two or three rational configurations.
A configuration consists of $n_2$ base points and an extra point of $\A^b\times\{0,1\}^c$ with integer coordinates, those of the lines between $0$ and $4$.
It also contains the determinant of the lower evaluation matrix at the base points, and an integer vector $w$ of weights without common divisor that annihilates all monomials of degree at most two, obtained by exact elimination over the integers, with $w_n\ne0$.
The joint differential is formed with these integer weights; this multiplies the second and third groups of columns by $w_n$, compared with the normalization $\omega_n=1$.
The file gives a set of $n_3$ columns; each of them and then each row of the resulting square matrix is divided by the greatest common divisor of its entries, and the file records the determinant of the resulting integer matrix, which is not zero.
The integer $X_r$ is the least common multiple of the lower determinant, of $w_n$ and of all the divisors used, and $B_r=\lvert\det\rvert\cdot X_r$.
If a prime $p$ does not divide $B_r$, then the reduction of the configuration modulo $p$ consists of points of $X$ over $\F_p$ at which the lower evaluation matrix is invertible, the weights normalized by $\omega_n=1$ are defined, and the selected columns of the joint differential have a nonzero determinant.
The primes dividing the greatest common divisor $G$ of the integers $B_r$ are:
\[
\begin{array}{ll}
\toprule
(e,c)&\text{primes dividing }G\\
\midrule
(5,5)&2\\
(6,6)&2,3\\
(7,7)&2,3\\
(9,8)&2,3,5,7,11,13,17,19,23,37,41,53,79,373\\
(11,9)&2,3,5,7,11,13,17,19,29,31,41,43,53,61,67,73,79,101,109,113,229,251,461\\
(12,10)&2,3,5,7,11,13,17,19,23,29,31,41,61,67,73,103,107,173,181,241,607,839\\
(13,10)&2,3,5,7,11,13,17,19,23,31,41,43,47,53,59,61,179\\
(14,11)&2,3,5,7,11,13,17,19,29,31,37,43,47,53,89,101,199,881\\
(15,11)&2,3,5,7,11,13,17,19,23,29,31,43,47,61,67,71,73,83,107,127,251,283\\
(15,12)&2,3,5,7,11,13,17,19,23,29,31,37,43,53,61,67,71,73,103,107,173,229,239,463\\
(16,12)&2,3,5,7,11,13,17,19,23,31,37,41,43,47,53,61,73,79,97,109,127,137,157,\\&331,383,769\\
(11,8)&2,3,5,7,11,13,17,19,23,29,31,37,41,71,79,89,97,101,103,107,167,331,859\\
\bottomrule
\end{array}
\]
The files also record the complete factorizations of $G$.
For each of these primes the file contains $n$ points over $\F_p$, or over $\F_{p^k}$ given by a monic irreducible polynomial of degree $k\le6$ over $\F_p$, at which the lower evaluation matrix is invertible and the joint differential has rank $n_3$ by exact elimination in that field.
For $(14,11)$, $(15,12)$ and $(16,12)$ the points for $p=2$ lie on the product of $b$ hyperbolas and $e-2b$ blocks of type $0$, and the columns are those of \cref{app:PB2:chaincols} for the hyperbolas and of the formula above for the blocks of type $0$.
The program \texttt{continuation\_round34\_boolean\_certificates.py}, with the option \texttt{--verify}, rebuilds the matrices, recomputes the lower determinants, the weights, the determinants of the selected columns, the integers $X_r$, the greatest common divisors and their factorizations, checks the irreducibility of the polynomials, and recomputes the finite ranks; the hyperbola cases use the program \texttt{continuation\_round34\_mixed\_graph.py}.
The archive contains the outputs of this verification for ten of the twelve files.
For the files of $(15,12)$ and $(16,12)$ it contains the certificates, whose determinants were computed with the same exact routines when the configurations were found, but no output of a separate run of the verification.
The computation establishes the existence of witnesses for the twelve pairs listed, over an algebraic closure of every prime field, and for no other pair.
\end{remark}

\begin{proof}[Proof of \cref{app:PB2:pairs}]
Let $(e,c)$ be one of the seventeen pairs.
Then $e\ge5$.
By \cref{app:PB2:six,app:PB2:twelve} there is a witness for $(e,c)$ over an algebraic closure of every prime field.
For fourteen of the pairs $c\le e-1$, and \cref{app:PB2:criterion}, case (i), gives the positive conclusions.
The remaining pairs $(5,5)$, $(6,6)$ and $(7,7)$ are covered by case (ii) of that theorem.
\end{proof}

\begin{remark}\label{app:PB2:second}
Several of the pairs have a second proof, which rests on a different computation.
The monotone implications between different values of $c$, described after \cref{src:15.2:lem1}, derive the positive result at $(e,c)$ from the positive result at $(e,c+1)$ when $c\le e-2$.
Applied to $(9,8)$, $(12,10)$ and $(15,12)$ they give $(9,7)$, $(12,9)$ and $(15,11)$ again.
The direct proofs of $(9,7)$ and $(12,9)$ use the chains of \cref{app:PB2:six}, while the second proofs use the products of lines and pairs of points of $(9,8)$ and $(12,10)$; the two proofs of $(15,11)$ use two different systems of \cref{app:PB2:cert4}.
For $(6,5)$ and $(7,6)$ the step from $c+1=e$ to $c=e-1$ is the last step mentioned there, and it holds only under the further conditions stated for it; so $(6,6)$ and $(7,7)$ give a second proof of a part of the conclusions at $(6,5)$ and $(7,6)$.
Finally, the certificate of $(11,8)$ in \cref{app:PB2:twelve} gives a second proof of the case $e=11$ of \cref{app:PB2:rows}.
\end{remark}

\subsection{Cleaving, monotonicity and the negative range}\label{sec:app:PB3}

This part of the appendix proves the statements of \cref{loc:S08:one-top} that compare different numbers $c$ of quadratic relations, and the statements made there about ranges that lie outside the band of \cref{src:15.2}.
There are four groups of results.

The first is part (vi) of \cref{src:15.2}: for $e\ge37$ and $\lfloor2e/3\rfloor+3\le c\le e$ the generic field law of type $(1,e,D_e-c,1)$ with full active pairing rank is not smoothable, and its multiplication tensor has border rank larger than its length.
This is \cref{app:PB3:negative}.
Its proof has two steps.
A comparison of dimensions, of the kind used for the full-square types in \cref{sec:src:15.5}, gives the statement at the smallest value of $c$.
The cleaving deformation of \cref{src:15.2:lem1} then carries it to the larger values of $c$.

The second group concerns the cleaving deformation itself.
The deformation needs data $\lambda$, $\phi$, $w$, and a given law need not carry them.
In \cref{app:PB3:cleaving-data} we show that the universal laws carry such data after a pure extension of the coefficient ring.
The consequence is \cref{app:PB3:thm1}: for one top direction a positive result for $c+1$ relations implies the positive result for $c$ relations, for every $c\le e-2$, and also for $c=e-1$ under conditions stated there.
The third group, in \cref{app:PB3:cleaving-multitop}, gives the same statements for two top directions and for any fixed number of top directions, together with a range of generic nonsmoothability for two top directions.

The fourth group, in \cref{app:PB3:nonunit}, treats pairings $x_iu_j=\delta_{ij}c_i\ell$ whose factors $c_i$ are not units.
Such pairings arise over valuation rings, and through them the results for normalized laws apply to algebras over arbitrary rings whose geometric fibers are local.
The same part states and proves the further ranges of the pair $(e,h)$ and of the active rank in which normalized laws have optimal multiplication rate: the two largest second layers with any active rank, second layers with at most $e$ quadratic relations when the active rank is at most six, and some smaller second layers when all generators are active and $e\le6$.

We use the notation of \cref{sec:src:15.1} and of \cref{loc:S08:one-top}.
The letter $k$ denotes the active rank of a pairing, as in \cref{src:15.2:def1}.
Fields are therefore denoted by $F$ in this part of the appendix, and $F$ is algebraically closed unless we say otherwise.
We write $S=F[x_1,\dots,x_e]$, and $S_d$ for its part of degree $d$.
The length of a law of type $(1,e,h,g)$ is $n=1+e+h+g$.

Several arguments below work with the family of all normalized laws of a given kind, so we fix a notation for it.
By the discussion after \cref{src:15.2:def1}, a normalized law of type $(1,e,h,1)$ with active rank $k$ over a ring $A$, together with its bases $x_1,\dots,x_e$ and $u_1,\dots,u_h$, is given by the following coefficients, which are arbitrary elements of $A$.
Firstly, a symmetric array $\beta^c_{ab}$ with $a,b,c\le k$, the active part of the quadratic product.
Secondly, the coefficients $\beta^j_{ab}=\beta^j_{ba}$ with $j>k$ and $a,b\le e$.
Thirdly, the top corrections $\tau_{ab}=\tau_{ba}$ with $a,b\le e$.
Let $U_{e,h,k}$ be the polynomial ring over $\Z$ in these coefficients, with one variable for each coefficient up to the symmetries just stated.
The law over $U_{e,h,k}$ that has the variables as its coefficients is called the universal normalized law.
Every normalized law of type $(1,e,h,1)$ with active rank $k$ over a ring $A$ is the base change of the universal one along the homomorphism $U_{e,h,k}\to A$ given by its coefficients.
Over the field $F$ the normalized laws are the points of an affine space, which we denote by $\mathcal N_{e,h,k}(F)$.
A statement about the generic field law with a given active rank is a statement about the laws in a dense open subset of this affine space.

\subsubsection{A criterion for generic nonsmoothability}\label{sec:app:PB3:criterion}

All negative statements of this part come from one comparison of dimensions.
A family of local algebras of length $n$ is compared with the algebras of functions on $n$ distinct points, inside a space of tuples of matrices.
This is the method of the proof of the negative interval in \cref{sec:src:15.5}.
We need it for other families than the one treated there.
We also need one implication that was not used there, from border rank back to smoothability.
So we state the method in a general form.

Let $\mathcal B$ be a set of $n$ monomials in $x_1,\dots,x_e$ that contains $1$ and $x_1,\dots,x_e$.
Let $\mathcal M$ be the affine space of $e$-tuples $X=(X_1,\dots,X_e)$ of square matrices of size $n$ over $F$, with rows and columns indexed by $\mathcal B$, and let $\mathbf e$ be the basis vector of $F^n$ whose index is the monomial $1$.
For a monomial $m$ we write $m(X)$ for the product of the matrices $X_i$, one factor for each variable of $m$ counted with its exponent, the factors being taken in the order of increasing index.

Let $B$ be an algebra of dimension $n$ over $F$.
We call a tuple $g=(g_1,\dots,g_e)$ of elements of $B$ a frame of $B$ for $\mathcal B$ if the elements $m(g)$ with $m\in\mathcal B$ form a basis of $B$.
For a frame $g$ we write
\[
\Theta(B,g)\in\mathcal M
\]
for the tuple of the matrices of multiplication by $g_1,\dots,g_e$ in the basis $(m(g))_{m\in\mathcal B}$.
The example to keep in mind is the algebra of functions on $n$ points.
For points $p_1,\dots,p_n$ of $F^e$ let $E(p)$ be the square matrix whose rows are indexed by the points and whose columns are indexed by $\mathcal B$, the entry being the value of the monomial at the point.
If $E(p)$ is invertible, the coordinate functions form a frame of the algebra $F^n$ of functions on $\{p_1,\dots,p_n\}$, and we write $\Theta(p)$ for the corresponding tuple.
Let
\[
\mathcal M_{\mathrm{red}}\subseteq\mathcal M
\]
be the closure of the set of all tuples $\Theta(p)$.
The next lemma says that, for an algebra with a frame, smoothability can be read off from the position of its tuple relative to $\mathcal M_{\mathrm{red}}$, and so can the property that the multiplication tensor has border rank at most $n$.

\begin{lemma}\label{app:PB3:lem1}
Let $\mathcal B$, $\mathcal M$ and $\mathcal M_{\mathrm{red}}$ be as above.
\begin{enumerate}[label=(\roman*)]
\item The set $\mathcal M_{\mathrm{red}}$ is irreducible of dimension at most $en$, and it contains a tuple whose first matrix has $n$ distinct eigenvalues.
\item If $B$ is smoothable and $g$ is a frame of $B$, then $\Theta(B,g)\in\mathcal M_{\mathrm{red}}$.
\item If the bilinear multiplication tensor of $B$ has border rank at most $n$ and $g$ is a frame of $B$, then $\Theta(B,g)\in\mathcal M_{\mathrm{red}}$.
\item If $g$ is a frame of $B$ and $\Theta(B,g)\in\mathcal M_{\mathrm{red}}$, then $B$ is smoothable.
\end{enumerate}
\end{lemma}

Parts (ii) and (iii) are Steps 5 and 7 of the proof of the negative interval in \cref{sec:src:15.5}, which used only that $\mathcal B$ is a set of $n$ monomials containing $1$ and the variables.
We repeat the arguments for an arbitrary set $\mathcal B$.
Part (iv) is the converse of (ii).
Its proof recovers the law of $B$ from the tuple by a polynomial formula.

\begin{proof}
(i) The monomials of $\mathcal B$ are linearly independent as functions on $F^e$, because $F$ is infinite.
Hence points $p_1,\dots,p_n$ with $E(p)$ invertible exist.
One chooses them one after the other.
If $p_1,\dots,p_{j-1}$ are chosen such that the minor of $E$ on these rows and on the first $j-1$ monomials is nonzero, then the minor on the first $j$ rows and the first $j$ monomials, expanded along its last row, is a combination of the first $j$ monomials evaluated at $p_j$ in which the $j$th monomial has a nonzero coefficient.
This combination is not the zero function, so $p_j$ can be chosen such that it does not vanish.
The tuples $(p_1,\dots,p_n)$ with $E(p)$ invertible thus form a nonempty open subset $\mathcal U$ of $(F^e)^n$, which is irreducible of dimension $en$.

In the basis of the indicator functions of the points, multiplication by the $i$th coordinate function is the diagonal matrix $\Delta_i(p)$ with entries $p_{1,i},\dots,p_{n,i}$, and the columns of $E(p)$ express the functions $m\in\mathcal B$ in this basis.
So
\[
\Theta(p)=\bigl(E(p)^{-1}\Delta_i(p)E(p)\bigr)_{1\le i\le e},
\]
and $p\mapsto\Theta(p)$ is a morphism from $\mathcal U$ to $\mathcal M$.
The closure of its image is irreducible of dimension at most $en$.
The tuples of points whose first coordinates $p_{1,1},\dots,p_{n,1}$ are pairwise distinct form a second nonempty open subset of $(F^e)^n$.
It meets $\mathcal U$, and at a point of the intersection the first matrix of $\Theta(p)$ is conjugate to a diagonal matrix with $n$ distinct entries.

(ii) We use the laws of \cref{sec:src:4.1} on the space $F^n$ with basis $e_0,\dots,e_{n-1}$, and the closure $S_n(F)$ of the split laws in $\mathcal H_n(F)$.
Let $\mathcal H^{\circ}$ be the set of laws in $\mathcal H_n(F)$ for which $(e_1,\dots,e_e)$ is a frame.
For a law in $\mathcal H^{\circ}$ let $T$ be the matrix whose columns are the coordinates of the elements $m(e_1,\dots,e_e)$, $m\in\mathcal B$.
Its entries are polynomials in the structure constants, and $\mathcal H^{\circ}$ is the open set where its determinant is not zero.
If $L_i$ is the matrix of multiplication by $e_i$ in the basis $e_0,\dots,e_{n-1}$, the tuple of the law is $(T^{-1}L_iT)_i$.
So the map that sends a law in $\mathcal H^{\circ}$ to its tuple is a morphism $\mathcal H^{\circ}\to\mathcal M$, which we denote by $\Theta$ again.

Let $\lambda$ be a split law in $\mathcal H^{\circ}$.
Choose an isomorphism of its algebra with the algebra of functions on the set $\{1,\dots,n\}$, let $f_i$ be the image of $e_i$, and put $p_j=(f_1(j),\dots,f_e(j))$.
The image of $m(e_1,\dots,e_e)$ is the function $j\mapsto m(p_j)$.
These functions form a basis, so $E(p)$ is invertible; in particular the points are distinct.
The isomorphism carries $e_i$ to the $i$th coordinate function on $\{p_1,\dots,p_n\}$, and therefore $\Theta(\lambda)=\Theta(p)$.

Now let $B$ be smoothable with frame $g$.
Order the basis $b_m=m(g)$ so that $b_1=1$ comes first and $b_{x_1}=g_1,\dots,b_{x_e}=g_e$ come next.
In this basis $B$ has a law $\lambda_B\in\mathcal H_n(F)$.
For this law the elements $m(e_1,\dots,e_e)$ are the basis vectors themselves, so $\lambda_B\in\mathcal H^{\circ}$ and $\Theta(\lambda_B)=\Theta(B,g)$.
Since $B$ is smoothable, $\lambda_B$ lies in the closure of the split laws.
The set $\mathcal H^{\circ}$ is open and contains $\lambda_B$, so $\lambda_B$ lies in the closure of the split laws that belong to $\mathcal H^{\circ}$.
By continuity $\Theta(\lambda_B)$ lies in the closure of their tuples, which is contained in $\mathcal M_{\mathrm{red}}$.

(iii) Consider tensors of format $n\times n\times n$ as bilinear maps $F^n\times F^n\to F^n$, the coordinates of $F^n$ being indexed by $\mathcal B$, and for a tensor $T$ and a vector $v$ let $T(v)$ be the matrix of $T(v,\cdot)$.
Let $\mathbf e_i$ be the basis vector whose index is the monomial $x_i$.
On the open set where $T(\mathbf e)$ is invertible put $Y_i=T(\mathbf e)^{-1}T(\mathbf e_i)$ for $1\le i\le e$.
Let $\mathcal T^{\circ}$ be the smaller open set on which, in addition, the vectors $m(Y)\mathbf e$ with $m\in\mathcal B$ form a basis.
Writing the matrices $Y_i$ in this basis defines a morphism
\[
\Psi\colon\mathcal T^{\circ}\longrightarrow\mathcal M .
\]
Let $T_B$ be the bilinear multiplication tensor of $B$ in the basis $b_m=m(g)$.
Then $T_B(v)$ is the matrix of multiplication by $v$.
So $T_B(\mathbf e)$ is the identity, $Y_i$ is multiplication by $g_i$, and $m(Y)\mathbf e$ is the coordinate vector of $b_m$, that is, the basis vector with index $m$.
Hence $T_B\in\mathcal T^{\circ}$ and $\Psi(T_B)=\Theta(B,g)$.

Let $T$ be a tensor of rank at most $n$ in $\mathcal T^{\circ}$, say $T(v)=\sum_{j=1}^{n}\alpha_j(v)\,c_j\beta_j$ with linear forms $\alpha_j,\beta_j$ and vectors $c_j$, where $c_j\beta_j$ denotes the matrix of rank one that sends a vector $u$ to $\beta_j(u)c_j$.
Since $T(\mathbf e)$ is invertible, the $c_j$ form a basis, the $\beta_j$ form a basis of the dual space, and $\alpha_j(\mathbf e)\ne0$.
Let $d_1,\dots,d_n$ be the basis dual to the $\beta_j$.
Then $T(v)d_j=\alpha_j(v)c_j$, and therefore
\[
T(\mathbf e)^{-1}T(v)\,d_j=\frac{\alpha_j(v)}{\alpha_j(\mathbf e)}\,d_j .
\]
The matrices $Y_1,\dots,Y_e$ are thus simultaneously diagonal in the basis $d_1,\dots,d_n$.
Their eigenvalues on $d_j$ form a point $p_j\in F^e$.
Write $\mathbf e=\sum_j\zeta_jd_j$.
Then $m(Y)\mathbf e=\sum_j\zeta_j\,m(p_j)\,d_j$.
These vectors form a basis only if all $\zeta_j$ are nonzero and $E(p)$ is invertible.
The linear map that sends $d_j$ to $\zeta_j^{-1}$ times the indicator function of $p_j$ carries $m(Y)\mathbf e$ to the function $m$ and $Y_i$ to multiplication by the $i$th coordinate function.
So $\Psi(T)=\Theta(p)$.

The morphism $\Psi$ therefore maps the tensors of rank at most $n$ in $\mathcal T^{\circ}$ into $\mathcal M_{\mathrm{red}}$.
If $T_B$ has border rank at most $n$, it lies in the closure of the tensors of rank at most $n$, hence in the closure of those that belong to the open set $\mathcal T^{\circ}$.
By continuity $\Theta(B,g)=\Psi(T_B)$ lies in $\mathcal M_{\mathrm{red}}$.

(iv) Define a map $\Lambda$ from $\mathcal M$ to the space of bilinear maps $F^n\times F^n\to F^n$ as follows.
The bilinear map $\Lambda(X)$ sends the pair of basis vectors with indices $m$ and $m'$ to the vector
\[
m(X)\,m'(X)\,\mathbf e .
\]
The entries of $\Lambda(X)$ are polynomials in the entries of $X$.
Let $g$ be a frame of an algebra $B$ and let $X=\Theta(B,g)$.
The matrices $X_i$ are the matrices of multiplication by the $g_i$ in the basis $b_m=m(g)$, so $m(X)$ is the matrix of multiplication by $b_m$, and $m(X)m'(X)\mathbf e$ is the coordinate vector of $b_mb_{m'}$.
Thus $\Lambda(\Theta(B,g))$ is the multiplication of $B$ written in the basis $(b_m)$.
With the ordering of the basis used in (ii) it is the law $\lambda_B$.
In particular $\Lambda(\Theta(p))$ is a split law for every $p$ with $E(p)$ invertible.

The bilinear maps that are commutative and associative and have the first basis vector as unit form a closed set, which is $\mathcal H_n(F)$, and $S_n(F)$ is closed in it.
The polynomial map $\Lambda$ sends the tuples $\Theta(p)$ into $S_n(F)$.
By continuity it sends their closure $\mathcal M_{\mathrm{red}}$ into $S_n(F)$.
So if $\Theta(B,g)\in\mathcal M_{\mathrm{red}}$, then $\lambda_B\in S_n(F)$, and $B$ is smoothable.
\end{proof}

By \cref{src:4.1:lem2} a smoothable algebra of length $n$ has a multiplication tensor of border rank at most $n$.
For an algebra with a frame, parts (iii) and (iv) of the lemma give the converse.
We state this as a corollary, since it is used in the proof of \cref{app:PB3:negative}.

\begin{corollary}\label{app:PB3:cor1}
Let $B$ be an algebra of dimension $n$ over $F$ that has a frame for some set $\mathcal B$ as above.
Then $B$ is smoothable if and only if its bilinear multiplication tensor has border rank at most $n$.
\end{corollary}

We now describe the families to which the comparison is applied.
Let $\mathcal P$ be an irreducible variety over $F$, and suppose that to each point $P$ of $\mathcal P$ an ideal $I_P$ of $S$ is attached such that the following holds.
\begin{enumerate}[label=(\alph*)]
\item The ideal $I_P$ contains a power of the ideal $(x_1,\dots,x_e)$, and the monomials of $\mathcal B$ form a basis of $S/I_P$.
\item For every $i$ and every $m\in\mathcal B$ the coordinates of $x_im$ in this basis are regular functions of $P$.
\item The function field of $\mathcal P$ is algebraic over the field generated over $F$ by the functions in (b).
\end{enumerate}
Such an assignment $(I_P)_{P\in\mathcal P}$ is called a family of local algebras with monomial basis $\mathcal B$.
Condition (c) says that the parameters of the family can be recovered, up to finitely many choices, from the multiplication of the algebra in the given basis.

\begin{proposition}\label{app:PB3:prop1}
Let $(I_P)_{P\in\mathcal P}$ be a family of local algebras with monomial basis $\mathcal B$, where $\mathcal B$ has $n$ elements, and suppose that
\[
\dim\mathcal P+e\ \ge\ en .
\]
Then the points $P$ for which the bilinear multiplication tensor of $S/I_P$ has border rank greater than $n$ form a dense open subset of $\mathcal P$.
For these points the algebra $S/I_P$ is not smoothable, and its multiplication tensors of every order have border rank greater than $n$.
\end{proposition}

The term $e$ on the left accounts for the translations of the support.
When the inequality is strict, the translated family is too large to fit into $\mathcal M_{\mathrm{red}}$.
When it is an equality, the translated family would have to fill $\mathcal M_{\mathrm{red}}$, and this is excluded because its matrices have a single eigenvalue.

\begin{proof}
Let $M_i(P)$ be the matrix of multiplication by $x_i$ on $S/I_P$ in the basis $\mathcal B$.
Its entries are the functions of condition (b).
The matrices $M_1(P),\dots,M_e(P)$ commute, and they are nilpotent because $I_P$ contains a power of $(x_1,\dots,x_e)$.
The class of a polynomial $f$ in $S/I_P$ has the coordinate vector $f(M_1(P),\dots,M_e(P))\,\mathbf e$.

Step 1 (the translated family).
For $a\in F^e$ let $I_{P,a}$ be the image of $I_P$ under the substitution $x\mapsto x-a$.
The substitution $x\mapsto x+a$ induces an isomorphism of $S/I_{P,a}$ with $S/I_P$.
So the elements $m(x-a)$, $m\in\mathcal B$, form a basis of $S/I_{P,a}$, and in this basis multiplication by $x_i$ has the matrix $M_i(P)+a_i$.
Let $G(P,a)$ be the matrix whose columns are the coordinates of the monomials $m(x)$, $m\in\mathcal B$, in this basis.
These columns are the vectors $m(M(P)+a)\,\mathbf e$, where $M(P)+a$ stands for the matrices $M_i(P)+a_i$.
So the entries of $G$ are regular functions on $\mathcal P\times F^e$, and $G(P,0)$ is the identity.
Let $\mathcal F$ be the open subset of $\mathcal P\times F^e$ where $G$ is invertible.
It contains $\mathcal P\times\{0\}$, and it is irreducible of dimension $\dim\mathcal P+e$.
For $(P,a)\in\mathcal F$ the monomials of $\mathcal B$ form a basis of $S/I_{P,a}$.
The variables then are a frame of this algebra, and its tuple is
\[
\Xi(P,a)=\bigl(G^{-1}(M_i(P)+a_i)\,G\bigr)_{1\le i\le e}.
\]
This defines a morphism $\Xi\colon\mathcal F\to\mathcal M$.

Step 2 (the dimension of the image).
Let $\mathcal X$ be the closure of $\Xi(\mathcal F)$.
We claim that $\dim\mathcal X=\dim\mathcal P+e$.
Write $X_1,\dots,X_e$ for the matrices of $\Xi(P,a)$, and let $L$ be the subfield of the function field of $\mathcal F$ generated over $F$ by their entries.
Its transcendence degree is $\dim\mathcal X$.
The characteristic polynomial of $X_i$ is $(t-a_i)^n$, because $M_i(P)$ is nilpotent.
So each $a_i$ is algebraic over $L$.
This holds also in a characteristic that divides $n$, where $a_i$ need not be a rational function of the entries.
Let $H$ be the matrix whose columns are the vectors $m(X-a)\,\mathbf e$, $m\in\mathcal B$, where $X-a$ stands for the matrices $X_i-a_i$.
Its entries lie in $L(a_1,\dots,a_e)$.
Its columns are the coordinates of the elements $m(x-a)$ in the basis of the monomials $m(x)$, so $H=G^{-1}$, and
\[
M_i(P)=H^{-1}(X_i-a_i)\,H .
\]
The entries of the matrices $M_i(P)$ therefore lie in $L(a_1,\dots,a_e)$.
By condition (c) the function field of $\mathcal P$ is algebraic over this field.
The function field of $\mathcal F$ is generated by the function field of $\mathcal P$ and the $a_i$, so it is algebraic over $L$.
This proves the claim.

Step 3 (comparison).
The structure constants of $S/I_P$ in the basis $\mathcal B$ are the coordinates of the vectors $m(M(P))\,m'(M(P))\,\mathbf e$, so they are regular functions of $P$.
The tensors of border rank at most $n$ form a closed set.
Hence the set $\mathcal P_0$ of the points $P$ for which the bilinear multiplication tensor of $S/I_P$ has border rank at most $n$ is closed in $\mathcal P$.

Suppose that $\mathcal P_0=\mathcal P$.
The algebra $S/I_{P,a}$ is isomorphic to $S/I_P$, and the border rank of a multiplication tensor does not depend on the basis.
So for every $(P,a)\in\mathcal F$ the multiplication tensor of $S/I_{P,a}$ has border rank at most $n$, and \cref{app:PB3:lem1}(iii) gives $\Xi(P,a)\in\mathcal M_{\mathrm{red}}$.
Hence $\mathcal X\subseteq\mathcal M_{\mathrm{red}}$.
By Step 2 and \cref{app:PB3:lem1}(i),
\[
\dim\mathcal P+e=\dim\mathcal X\le\dim\mathcal M_{\mathrm{red}}\le en .
\]
With the hypothesis this forces $\dim\mathcal X=\dim\mathcal M_{\mathrm{red}}$.
A closed subset of an irreducible variety that has the same dimension is the whole variety, so $\mathcal X=\mathcal M_{\mathrm{red}}$.
Now the discriminant of the characteristic polynomial of the first matrix is a polynomial function on $\mathcal M$.
It vanishes on $\Xi(\mathcal F)$, where this characteristic polynomial is $(t-a_1)^n$ and $n\ge2$.
So it vanishes on $\mathcal X$.
It does not vanish identically on $\mathcal M_{\mathrm{red}}$, by \cref{app:PB3:lem1}(i).
This contradiction shows that $\mathcal P_0\ne\mathcal P$.

The complement of $\mathcal P_0$ is thus a nonempty open subset of the irreducible variety $\mathcal P$, hence dense.
For $P$ outside $\mathcal P_0$ the algebra $S/I_P$ is not smoothable, by \cref{src:4.1:lem2}.
The multiplication tensors of higher order restrict to the bilinear one when the extra inputs are specialized to the unit, and restriction does not increase border rank.
\end{proof}

We apply the proposition to local algebras with a top layer of dimension one.
Let $B$ be a local algebra over $F$ with radical $\mathfrak n$ and Hilbert function $(1,e,h,1)$.
Multiplication induces a pairing between $\mathfrak n/\mathfrak n^2$ and $\mathfrak n^2/\mathfrak n^3$ with values in the line $\mathfrak n^3$, and we call its rank the pairing rank of $B$.
If $V$ is a complement of $\mathfrak n^2$ in $\mathfrak n$ and $W$ a complement of $\mathfrak n^3$ in $\mathfrak n^2$, then $B=F1\oplus V\oplus W\oplus\mathfrak n^3$ is a field law of type $(1,e,h,1)$.
Bases of $V$ and $W$ can be chosen in which the pairing has the matrix of \cref{src:15.2:def1}, with $k$ the pairing rank.
So $B$ is the algebra of a normalized law with active rank $k$.
Conversely, a normalized law over $F$ with active rank $k\ge1$ and onto quadratic product is a local algebra with Hilbert function $(1,e,h,1)$ and pairing rank $k$: its radical is $V\oplus W\oplus F\ell$, the square of the radical is $W\oplus F\ell$ because $VV$ maps onto $W$ modulo $\ell$ and $x_1u_1=\ell$, and the cube is $F\ell$.

The next proposition is the count of dimensions for these algebras.
On its left side, $e$ stands for the translations, $k(e-k)$ for the choice of the directions that do not pair, $\binom{k+2}{3}-1$ for a cubic form in $k$ variables up to a factor, and $(h-k+1)(D_e-h)$ for the quadratic relations together with their top corrections.

\begin{proposition}\label{app:PB3:prop2}
Let $1\le k\le\min(e,h)$ and $h\le D_e$, and put $n=e+h+2$.
Suppose that
\begin{equation}\label{eq:PB3:count}
e+k(e-k)+\binom{k+2}{3}-1+(h-k+1)(D_e-h)\ \ge\ en .
\end{equation}
Then, over every algebraically closed field $F$, the normalized laws of type $(1,e,h,1)$ with active rank $k$ whose bilinear multiplication tensor has border rank greater than $n$ form a dense open subset of $\mathcal N_{e,h,k}(F)$.
These laws are not smoothable, and their multiplication tensors of every order have border rank greater than $n$.
\end{proposition}

The proposition does not compare asymptotic ranks, and it says nothing about the types for which \eqref{eq:PB3:count} fails.

\begin{proof}
Put $c=D_e-h$.
We construct a family of local algebras with Hilbert function $(1,e,h,1)$ and pairing rank $k$ that has as many parameters as the left side of \eqref{eq:PB3:count} without the term $e$, and apply \cref{app:PB3:prop1}.

Step 1 (the parameters).
Fix the cubic monomial $q_3=x_1^3$ and the quadratic monomials $p_l=x_l^2$ for $1\le l\le k$.
Fix a set $R$ of $c$ quadratic monomials different from $p_1,\dots,p_k$; this is possible since $c\le D_e-k$.
The parameters are
\begin{itemize}
\item a matrix $(y_{ji})$ with $1\le j\le e-k$ and $1\le i\le k$;
\item a number $\varphi_f$ for each cubic monomial $f$ in the variables $x_1,\dots,x_k$, with $\varphi_{q_3}=1$;
\item a number $\kappa_{r,m}$ for each $r\in R$ and each quadratic monomial $m$ outside $R\cup\{p_1,\dots,p_k\}$;
\item a number $\lambda_r$ for each $r\in R$.
\end{itemize}
Their number is
\[
k(e-k)+\binom{k+2}{3}-1+c\,(D_e-k-c)+c
=k(e-k)+\binom{k+2}{3}-1+(h-k+1)(D_e-h).
\]
Let $\varphi$ be the linear form on the cubic forms in $x_1,\dots,x_k$ with the values $\varphi_f$ on the monomials, and define a linear form $\Phi$ on $S_3$ by
\[
\Phi\bigl(f(x_1,\dots,x_e)\bigr)=\varphi\Bigl(f\bigl(x_1,\dots,x_k,\textstyle\sum_iy_{1i}x_i,\dots,\sum_iy_{e-k,i}x_i\bigr)\Bigr).
\]
So $\Phi$ vanishes on $YS_2$, where $Y\subseteq S_1$ is the span of the forms $x_{k+j}-\sum_iy_{ji}x_i$, and $\Phi(q_3)=1$.
Let $\pi$ be the determinant of the matrix $(\Phi(x_ip_l))_{i,l\le k}$, and let $\mathcal P$ be the open subset of the affine space of parameters where $\pi\ne0$.
It is not empty: for $y=0$ and $\varphi$ the diagonal form, with $\varphi_{x_i^3}=1$ and all other values zero, the matrix is the identity.
Being open in an affine space, $\mathcal P$ is irreducible.

Step 2 (the ideals).
Let $P\in\mathcal P$.
The linear map $x\mapsto\Phi(x\,\cdot\,)$ from $S_1$ to the dual of $S_2$ vanishes on $Y$, and its rank is at least $k$ because $\pi\ne0$.
So its rank is $k$, and the space
\[
A_\Phi=\{Q\in S_2:\Phi(xQ)=0\text{ for all }x\in S_1\}
\]
has dimension $D_e-k$.
For a quadratic monomial $m$ different from the $p_l$ let $\gamma_{m,1},\dots,\gamma_{m,k}$ be the solution of the linear system $\Phi(x_im)=\sum_l\gamma_{m,l}\Phi(x_ip_l)$, $1\le i\le k$, and put $b_m=m-\sum_l\gamma_{m,l}p_l$.
Then $\Phi(x_ib_m)=0$ for $i\le k$, hence for all $i$, since $x_{k+j}$ is congruent modulo $Y$ to a combination of $x_1,\dots,x_k$.
The $D_e-k$ forms $b_m$ are linearly independent, so they are a basis of $A_\Phi$.
The $\gamma_{m,l}$ are regular functions on $\mathcal P$.
For $r\in R$ put
\[
Q_r=b_r+\sum_m\kappa_{r,m}\,b_m ,
\]
the sum being over the quadratic monomials outside $R\cup\{p_1,\dots,p_k\}$, and let $K_2$ be the span of the $Q_r$.
The monomial $r'\in R$ occurs in $Q_r$ with coefficient $1$ if $r'=r$ and $0$ otherwise.
So $K_2$ has dimension $c$, and the $h$ quadratic monomials outside $R$ form a basis of $S_2/K_2$.
Define
\[
I_P=\operatorname{span}\{Q_r-\lambda_rq_3:r\in R\}+\ker\Phi+(x_1,\dots,x_e)^4 .
\]
This is an ideal.
Indeed, for a variable $x$ the product $x(Q_r-\lambda_rq_3)$ is the sum of $xQ_r$, which lies in $\ker\Phi$ because $Q_r\in A_\Phi$, and of an element of degree four; and $x\ker\Phi$ consists of forms of degree four.

Let $\mathcal B$ consist of $1$, the variables, the quadratic monomials outside $R$, and $q_3$.
It has $n=e+h+2$ elements.
We check the three conditions of a family with monomial basis $\mathcal B$.

For (a), modulo $I_P$ each $r\in R$ is congruent to a combination of the quadratic monomials outside $R$ and of $q_3$, and each cubic form $f$ is congruent to $\Phi(f)q_3$.
So $\mathcal B$ spans $S/I_P$.
Suppose that a combination of the elements of $\mathcal B$ lies in $I_P$.
An element of $I_P$ has no terms of degree at most one, and its part of degree two lies in $K_2$.
A nonzero element of $K_2$ involves a monomial of $R$.
So the combination is a multiple $\zeta q_3$, with part of degree two equal to zero; such an element of $I_P$ lies in $\ker\Phi+(x_1,\dots,x_e)^4$, and $\zeta=\zeta\Phi(q_3)=0$.
Hence $\mathcal B$ is a basis of $S/I_P$.

For (b), let $Q_r=r+\sum_{m\notin R}\kappa'_{r,m}m$ be the expansion of $Q_r$ in monomials; the $\kappa'_{r,m}$ are regular functions on $\mathcal P$.
The products of a variable with the elements of $\mathcal B$ are as follows.
A product $x_ix_j$ outside $R$ is an element of $\mathcal B$.
A product $x_ix_j=r\in R$ is congruent to $-\sum_{m\notin R}\kappa'_{r,m}m+\lambda_rq_3$.
The product of $x_i$ with a quadratic monomial $m\notin R$ is congruent to $\Phi(x_im)q_3$, and $x_iq_3$ is congruent to zero.
All these coordinates are regular functions on $\mathcal P$.

For (c), let $L_0$ be the field generated over $F$ by the coordinates just listed.
It contains the $\kappa'_{r,m}$, the $\lambda_r$ and the values $\Phi(x_im)$ for $m\notin R$.
For $r\in R$ we have $\Phi(x_ir)=-\sum_{m\notin R}\kappa'_{r,m}\Phi(x_im)$, because $\Phi(x_iQ_r)=0$.
So $L_0$ contains the values of $\Phi$ on all cubic monomials.
Among them are the parameters $\varphi_f$.
The parameters $y_{ji}$ are the solution of the linear system $\Phi(x_{k+j}p_l)=\sum_iy_{ji}\Phi(x_ip_l)$, $1\le l\le k$, whose matrix has determinant $\pi$; so they lie in $L_0$.
The parameter $\kappa_{r,m}$ is equal to $\kappa'_{r,m}$ when $m$ lies outside $R\cup\{p_1,\dots,p_k\}$, because such a monomial $m$ occurs in $b_m$ only.
So $L_0$ is the function field of $\mathcal P$.

Step 3 (the members of the family).
Let $P\in\mathcal P$ and $B=S/I_P$, with radical $\mathfrak n$ generated by the variables.
By the description of the basis, $\mathfrak n^2$ is spanned by the quadratic monomials outside $R$ and by $q_3$, the cube $\mathfrak n^3$ is the line spanned by $q_3$, and $\mathfrak n^4=0$.
So $B$ has Hilbert function $(1,e,h,1)$.
The product of a linear form $x$ and a quadratic form $Q$ is $\Phi(xQ)q_3$, so the pairing rank of $B$ is the rank of $x\mapsto\Phi(x\,\cdot\,)$, which is $k$.
By the remarks before the proposition, $B$ is the algebra of a normalized law of type $(1,e,h,1)$ with active rank $k$.

Step 4 (conclusion).
By Step 1 we have $\dim\mathcal P+e\ge en$, which is \eqref{eq:PB3:count}.
\Cref{app:PB3:prop1} gives a point $P$ for which the bilinear multiplication tensor of $S/I_P$ has border rank greater than $n$.
By Step 3 this is the tensor of a point of $\mathcal N_{e,h,k}(F)$, in another basis.
The multiplication tensor of a normalized law, in the basis $1,x_1,\dots,x_e,u_1,\dots,u_h,\ell$, depends linearly on the point of $\mathcal N_{e,h,k}(F)$.
So the points whose tensor has border rank at most $n$ form a closed subset, and we have just seen that it is not the whole affine space.
Its complement is open and dense.
The last sentence of the proposition follows as in the proof of \cref{app:PB3:prop1}.
\end{proof}

\subsubsection{Cleaving data on the universal families}\label{app:PB3:cleaving-data}

The cleaving deformation of \cref{src:15.2:lem1} starts from a structural law $C$ over a ring $A$ and from data $\lambda$, $\phi$, $w$.
It produces a law over $A[t]$ that is $C$ at $t=0$ and that, after $t$ is inverted, is the product of a factor of rank one and of the quotient law $C/Aw$, which has one more quadratic relation.
A given law need not carry such data, and when it does, the data may exist only after some elements of $A$ are inverted.
We therefore work with the universal laws.
The laws that carry data, together with a choice of the data, are parametrized by a ring $P$ over the coefficient ring $U$ of the universal law.
We show that $P$ is flat over $U$ and that $P/pP$ is not zero for any prime number $p$.
Then $U\subset P$ is pure as an inclusion of abelian groups, and a bound on the rate that holds over $P$ descends to $U$ by \cref{src:2.5} and then specializes to every law.
No element of the given law is inverted.
That $P/pP$ is not zero is shown by exhibiting, over an algebraic closure of each prime field, one explicit law that carries data.

We fix some notation.
For a linear form $\lambda\colon V\to A$ and an element $Q$ of $\Sym^2V$ we write $Q(\lambda)$ for the image of $Q$ under the linear map $\Sym^2V\to A$ that sends $xy$ to $\lambda(x)\lambda(y)$.
If $x_1,\dots,x_e$ is a basis of $V$ and $\lambda_i=\lambda(x_i)$, this is the value of the quadratic polynomial $Q$ at the point $(\lambda_1,\dots,\lambda_e)$.
The first condition of \cref{src:15.2:lem1} then reads $\phi(\beta(Q))=Q(\lambda)$ for all $Q\in\Sym^2V$.
When $\beta$ is onto, the form $\phi$ is determined by $\lambda$, and it exists if and only if $Q(\lambda)=0$ for every quadratic relation $Q$.
In this case $\lambda$ is a common zero of the quadratic relations.
The other conditions ask for an element $w$ of $W$ with $\mu(w)=0$, which means that $w$ is annihilated by $V$, and with $\phi(w)=1$.
If $q\in\Sym^2V$ is such that $\beta(q)$ is a multiple of $w$ by a unit, then the quadratic relations of the quotient law $C/Aw$ are spanned by those of $C$ and by $q$.

We begin with the two consequences of the deformation.
The first was explained after \cref{src:15.2:lem1}, and the second is its analogue for smoothability.

\begin{lemma}\label{app:PB3:lem2}
Let $C$ be a structural law of length $n$ over a nonzero ring $A$, with data $\lambda$, $\phi$, $w$ as in \cref{src:15.2:lem1}.
\begin{enumerate}[label=(\roman*)]
\item If the base change of the quotient law $C/Aw$ to $A[t,t^{-1}]$ has optimal multiplication rate, then $C$ has optimal multiplication rate over $A$.
\item If $A=F$ is an algebraically closed field and the algebra $C/Fw$ is smoothable, then $C$ is smoothable.
\end{enumerate}
\end{lemma}

\begin{proof}
(i) By \cref{src:15.2:lem1}(ii) the deformed law over $A[t,t^{-1}]$ is the product of a split factor of rank one and of the base change of $C/Aw$, whose length is $n-1$.
Its multiplication tensors are the direct sums of those of the factors, and asymptotic rank is subadditive under direct sums, as shown in the proof of \cref{src:14.9:thm1}.
So the deformed law has rate at most $1+(n-1)=n$ over $A[t,t^{-1}]$.
By \cref{src:14.9:lem1} its specialization at $t=0$, which is $C$, has rate at most $n$ over $A$.
The lower bound is \eqref{eq:src:4.1}.

(ii) Choose bases of $V$, of $\ker\phi$ and of $L$.
Together with $1$ and $w$ they form a basis of the deformed law, and in this basis its structure constants are polynomials in $t$ with coefficients in $F$.
For $t_0\in F$ let $C(t_0)$ be the law obtained by the substitution $t\mapsto t_0$, so that $C(0)=C$.
Let $t_0\ne0$.
The identities in the proof of \cref{src:15.2:lem1}(ii) hold after this substitution: $w/t_0^2$ is an idempotent of $C(t_0)$, it spans an ideal, and the complementary factor is isomorphic to $C/Fw$.
So $C(t_0)$ is isomorphic to $F\times C/Fw$.
A product of smoothable algebras is smoothable, by \cref{src:A:lem2}(i).
Hence $C(t_0)$ lies in the closure $S_n(F)$ of the split laws for every $t_0\ne0$.
The law $C(t_0)$ depends polynomially on $t_0$ and $S_n(F)$ is closed, so $C(0)$ lies in $S_n(F)$ as well.
\end{proof}

\paragraph{Two systems of quadrics.}
The explicit laws are built from two systems of quadratic forms with integer coefficients.
For them we name the variables $x_0,y_1,\dots,y_{e-1}$.
The first system depends on an integer $d$ with $1\le d\le e-1$ and consists of the $d$ forms
\begin{equation}\label{eq:PB3:shared}
Q_i=y_i\Bigl(x_0+\sum_{j\le d,\ j\ne i}y_j\Bigr)\qquad(1\le i\le d).
\end{equation}
The variables $y_{d+1},\dots,y_{e-1}$ do not occur in them.
Each of the forms contains the monomial $x_0y_i$, and no other form of the system contains this monomial.
None of them contains the square of a variable.
The second system consists of the $e$ forms
\begin{equation}\label{eq:PB3:squares}
Q_i=y_i^2+x_0y_i\quad(1\le i\le e-1),\qquad q=x_0^2 .
\end{equation}
For a system of quadratic forms we call the products of the forms with the variables its cubic consequences, as in \cref{src:15.1:def2}.

\begin{lemma}\label{app:PB3:lem3}
\begin{enumerate}[label=(\roman*)]
\item For every $d$ the $de$ cubic consequences of the system \eqref{eq:PB3:shared} are linearly independent over every field.
More precisely, the integer matrix of their coefficients has a minor of size $de$ that is equal to $1$ or $-1$.
\item The $e^2$ cubic consequences of the system \eqref{eq:PB3:squares} are linearly independent over every field, and together with the cubic monomials that are products of three distinct variables they form a basis of the cubic forms.
A linear form $\Phi$ on the cubic forms vanishes on these consequences if and only if
\[
\Phi(y_i^2y_j)=-\Phi(x_0y_iy_j)\quad(i\ne j)
\]
and $\Phi$ vanishes on all other cubic monomials that are divisible by the square of a variable.
The values of $\Phi$ on the products of three distinct variables are arbitrary.
\end{enumerate}
\end{lemma}

\begin{proof}
(i) In this proof the indices $i,j$ run from $1$ to $d$ and the index $l$ runs from $d+1$ to $e-1$.
We have
\begin{align*}
x_0Q_i&=x_0^2y_i+\sum_{j\ne i}x_0y_iy_j,\qquad
y_iQ_i=x_0y_i^2+\sum_{j\ne i}y_i^2y_j,\\
y_jQ_i&=x_0y_iy_j+y_iy_j^2+\sum_{j'\ne i,j}y_iy_jy_{j'}\qquad(j\ne i),\\
y_lQ_i&=x_0y_iy_l+\sum_{j\ne i}y_iy_jy_l .
\end{align*}
For $i<j$ replace the form $y_iQ_j$ by the difference
\[
D_{ij}=y_jQ_i-y_iQ_j=y_iy_j^2-y_i^2y_j .
\]
This does not change the span.
We arrange the resulting $de$ forms in five groups and attach a cubic monomial to each form:
\begin{center}
\begin{tabular}{@{}lll@{}}
\toprule
group & form & monomial\\
\midrule
1 & $x_0Q_i$ & $x_0^2y_i$\\
2 & $y_iQ_i$ & $x_0y_i^2$\\
3 & $y_jQ_i$, $i<j$ & $x_0y_iy_j$\\
4 & $D_{ij}$, $i<j$ & $y_i^2y_j$\\
5 & $y_lQ_i$ & $x_0y_iy_l$\\
\bottomrule
\end{tabular}
\end{center}
The attached monomials are distinct, and their number is $2d+2\binom d2+d(e-1-d)=de$.
Consider the square matrix of the coefficients of these monomials in the forms.
The monomial $x_0^2y_i$ occurs in $x_0Q_i$ and in no other form of the list.
The monomial $x_0y_i^2$ occurs in $y_iQ_i$ and in no other form.
The monomial $x_0y_iy_j$ with $i<j$ occurs in $y_jQ_i$, in the forms $x_0Q_i$ and $x_0Q_j$ of group 1, and in no other form; in particular it has cancelled in $D_{ij}$.
The monomial $y_i^2y_j$ with $i<j$ occurs in $D_{ij}$, with coefficient $-1$, in the form $y_iQ_i$ of group 2, and in no other form.
The monomial $x_0y_iy_l$ occurs in $y_lQ_i$ and in no other form, and the forms of group 5 contain none of the monomials attached to the first four groups, since all their monomials are divisible by some $y_l$.
With the groups in the order given, the matrix is therefore triangular, with diagonal entries $1$ and $-1$.
Its determinant is $1$ or $-1$.

(ii) Order the monomials so that every $y_i$ is larger than $x_0$.
The leading monomial of $Q_i$ is $y_i^2$ and that of $q$ is $x_0^2$, so the leading monomials of the cubic consequences are the monomials $vy_i^2$ and $vx_0^2$ with $v$ a variable.
A cubic monomial is divisible by the square of at most one variable.
So these $e^2$ leading monomials are distinct, and they are all the cubic monomials that are divisible by a square.
The leading coefficients are $1$.
Hence the consequences are linearly independent over every field, and the products of three distinct variables span a complement of their span.
A linear form $\Phi$ that vanishes on the consequences is thus determined by its values on the products of three distinct variables, and these are arbitrary.
The conditions $\Phi(vx_0^2)=0$ say that $\Phi(x_0^3)=0$ and $\Phi(x_0^2y_i)=0$.
The conditions $\Phi(vy_i^2)=-\Phi(vx_0y_i)$ give in turn $\Phi(x_0y_i^2)=-\Phi(x_0^2y_i)=0$, then $\Phi(y_i^3)=-\Phi(x_0y_i^2)=0$, and $\Phi(y_i^2y_j)=-\Phi(x_0y_iy_j)$ for $j\ne i$.
\end{proof}

For the second system we need linear forms $\Phi$ whose pairing has full rank.
They are obtained from the following combinatorial pattern, which is used again in \cref{app:PB3:cleaving-multitop}.
Let $Z$ be a finite set that is divided into blocks of odd size at least three.
In each block choose one element, the center, and divide the other elements, the leaves, into pairs; the two leaves of a pair are called partners.
A star triple is a set $\{a,b,b'\}$ formed by a center $a$ and a pair of partners $b,b'$ in its block.
To each $z\in Z$ we attach a subset $\varpi(z)$ of two elements of $Z$, its pivot pair.
If $z$ is a center, $\varpi(z)$ is one of the pairs of partners of its block, chosen once and for all.
If $z$ is a leaf, $\varpi(z)$ consists of the center of its block and of the partner of $z$.

\begin{lemma}\label{app:PB3:lem4}
In this situation the pivot pairs $\varpi(z)$, $z\in Z$, are distinct, and each of them lies in one block.
For $z,z'\in Z$ with $z'\notin\varpi(z)$, the set $\{z'\}\cup\varpi(z)$ is a star triple if and only if $z'=z$.
\end{lemma}

\begin{proof}
The pivot pair of a center contains no center, and the pivot pair of a leaf contains one.
Two centers lie in different blocks, so their pivot pairs differ.
The pivot pair of a leaf determines the partner of the leaf, hence the leaf.
This proves the first assertion.
If $\varpi(z)$ is a pair of partners, the only star triple that contains it is its union with the center of the block, and this center is $z$.
If $\varpi(z)$ consists of a center $a$ and a leaf $b$, the only star triple that contains it is $\{a,b,b'\}$ with $b'$ the partner of $b$, and $b'=z$.
\end{proof}

The next two lemmas collect the properties of the two systems that are used below.
The first uses the system \eqref{eq:PB3:shared} with $d=c+1$, and the second uses the system \eqref{eq:PB3:squares}.

\begin{lemma}\label{app:PB3:lem5}
Let $e\ge2$ and $0\le c\le e-2$, and let $a\in F$ be different from $0$ and $-1$.
Let $Q_1,\dots,Q_{c+1}$ be the forms \eqref{eq:PB3:shared} with $d=c+1$, put $q=Q_{c+1}$, and let $\lambda$ be the linear form on $S_1$ with
\[
\lambda(x_0)=1,\qquad\lambda(y_{c+1})=a,\qquad\lambda(y_i)=0\quad(i\ne c+1).
\]
\begin{enumerate}[label=(\roman*)]
\item $Q_i(\lambda)=0$ for $i\le c$, and $q(\lambda)=a\ne0$.
\item The matrix of the partial derivatives $\partial Q_i/\partial y_j$ with $i,j\le c$, evaluated at $\lambda$, is $1+a$ times the identity matrix.
\item The $(c+1)e$ cubic consequences of $Q_1,\dots,Q_c,q$ are linearly independent.
\item Every linear form on $S_3$ that vanishes on all cubic monomials other than the cubes of the variables vanishes on these consequences.
\end{enumerate}
\end{lemma}

\begin{proof}
For $i\le c$ the factor $y_i$ of $Q_i$ vanishes at $\lambda$, and $q(\lambda)=a(1+0)=a$.
The derivative of $Q_i$ with respect to $y_i$ is $x_0+\sum_{j\le c+1,\,j\ne i}y_j$, with value $1+a$ at $\lambda$ for $i\le c$.
Its derivative with respect to $y_j$, for $j\ne i$, is $y_i$, with value zero for $i\le c$.
Part (iii) follows from \cref{app:PB3:lem3}(i).
For (iv), the forms \eqref{eq:PB3:shared} contain no square, so their cubic consequences contain no cube of a variable.
\end{proof}

\begin{lemma}\label{app:PB3:lem6}
Let $e\ge5$, let $Q_1,\dots,Q_{e-1}$ and $q$ be the forms \eqref{eq:PB3:squares}, and let $\lambda$ be the linear form on $S_1$ with $\lambda(x_0)=1$ and $\lambda(y_i)=0$ for all $i$.
\begin{enumerate}[label=(\roman*)]
\item $Q_i(\lambda)=0$ for all $i$, and $q(\lambda)=1$.
\item The matrix of the partial derivatives $\partial Q_i/\partial y_j$, evaluated at $\lambda$, is the identity matrix.
\item The $e^2$ cubic consequences of $Q_1,\dots,Q_{e-1},q$ are linearly independent.
\item There is a linear form $\Phi$ on $S_3$ that vanishes on these consequences and for which the $e$ linear forms $Q\mapsto\Phi(vQ)$ on $S_2$, one for each variable $v$, are linearly independent.
\end{enumerate}
\end{lemma}

\begin{proof}
Parts (i) and (ii) are immediate: $\partial Q_i/\partial y_j$ is $2y_i+x_0$ for $j=i$ and zero otherwise.
Part (iii) is \cref{app:PB3:lem3}(ii).

For (iv) divide the set $Z$ of the $e$ variables into blocks as follows.
If $e$ is odd, there is one block.
If $e$ is even, there are two blocks, of sizes $3$ and $e-3$; here $e\ge6$, so that both sizes are odd and at least three.
Let $x_0$ be the center of its block, choose the center of the other block if there is one, and divide the leaves into pairs.
By \cref{app:PB3:lem3}(ii) there is a unique linear form $\Phi$ on $S_3$ that vanishes on the consequences and whose value on a product of three distinct variables is $1$ if the three variables form a star triple and $0$ otherwise.

For a variable $z$ let $m_z$ be the product of the two variables of its pivot pair $\varpi(z)$.
By \cref{app:PB3:lem4} these are $e$ distinct quadratic monomials.
We show that the matrix with entries $\Phi(z'm_z)$, with rows indexed by $z'$ and columns by $z$, has determinant $1$.
If $z'\notin\varpi(z)$, the entry is $1$ for $z'=z$ and $0$ otherwise, by \cref{app:PB3:lem4}.
Let $z'\in\varpi(z)$, and let $z''$ be the other element of the pivot pair, so that the entry is $\Phi(z'^2z'')$.
By \cref{app:PB3:lem3}(ii) this is zero if $z'=x_0$ or $z''=x_0$, and otherwise it is $-\Phi(x_0z'z'')$.
The set $\{x_0,z',z''\}$ is a star triple only if $z'$ and $z''$ are partners in the block of $x_0$, and the pivot pair $\{z',z''\}$ is a pair of partners only if $z$ is a center.
So the entry is nonzero only for $z=x_0$ and for $z'$ one of the two leaves of $\varpi(x_0)$.
The matrix is therefore the identity matrix with two more entries in the column of $x_0$, in rows different from the row of $x_0$.
Its determinant is $1$.
\end{proof}

\paragraph{Normalized laws.}
We can now treat the universal normalized law.
Recall the ring $U_{e,h,k}$ and the affine space $\mathcal N_{e,h,k}(F)$ from the beginning of \cref{sec:app:PB3}.

\begin{proposition}\label{app:PB3:prop3}
Let $e\ge2$, $1\le k\le e$ and $0\le c\le e-2$; or let $e\ge5$, $k=e$ and $c=e-1$.
Put $h=D_e-c$ and $U=U_{e,h,k}$, and let $C_U$ be the universal normalized law of type $(1,e,h,1)$ with active rank $k$.
There is a ring $P$ with a homomorphism $U\to P$ that has the following properties.
\begin{enumerate}[label=(\roman*)]
\item $P$ is flat over $U$, and $P/pP$ is not zero for any prime number $p$.
Consequently $U\to P$ is injective, the ring $P$ is torsion-free as an abelian group, the maps $U/pU\to P/pP$ are injective, and $U\subset P$ is pure as an inclusion of abelian groups.
\item The law $C_U\otimes_UP$ carries data $\lambda$, $\phi$, $w$ as in \cref{src:15.2:lem1}, with $\ker\phi$ free.
\item The quotient of $C_U\otimes_UP$ by $Pw$ is a normalized law of type $(1,e,h-1,1)$ with active rank $k$.
\item For every algebraically closed field $F$, the image of the map from the $F$-points of $\Spec P$ to $\mathcal N_{e,h,k}(F)$ is dense.
\end{enumerate}
\end{proposition}

The ring $P$ is obtained from $U$ by adjoining the coordinates of a common zero $\lambda$ of the quadratic relations and by inverting three elements.
The first makes the quadratic product onto, the second is a Jacobian determinant that makes the extension flat, and the third is the value of $\phi$ on a basis vector of $W$ that is annihilated by $V$.

\begin{proof}
We write the basis of $V$ as $x_0,y_1,\dots,y_r$, where $x_0=x_1$ and $y_i=x_{i+1}$, and $r=e-1$.
So $x_0$ is active.
In the first case of the proposition let $Q^0_1,\dots,Q^0_c$ and $q^0$ be the forms $Q_1,\dots,Q_c$ and $q$ of \cref{app:PB3:lem5}, put $r_i=x_0y_i$ for $i\le c$, and call $y_1,\dots,y_c$ the dependent variables.
In the second case let $Q^0_1,\dots,Q^0_c$ and $q^0$ be the forms of \cref{app:PB3:lem6}, put $r_i=y_i^2$ for $i\le c=e-1$, and call $y_1,\dots,y_{e-1}$ the dependent variables.
In both cases $Q^0_i$ is the sum of the monomial $r_i$ and of monomials outside $R=\{r_1,\dots,r_c\}$.
We call the monomials of $R$ the pivots.
In both cases $h\ge e+1$, since $D_e-(e-1)\ge e+1$ for $e\ge3$ and $D_2-0=3$.
So the basis $u_1,\dots,u_h$ of $W$ has a vector $u_{j_0}$ with $j_0>k$, and we fix such an index $j_0$.

Step 1 (construction of $P$).
Let $\Delta\in U$ be the determinant of the square matrix of size $h$ that expresses the elements $\beta(m)$, for the quadratic monomials $m$ outside $R$, in the basis $u_1,\dots,u_h$ of the universal law.
Over $U[1/\Delta]$ the elements $\beta(m)$ with $m\notin R$ form a basis of $W$.
So $\beta$ is onto there, and its kernel is free with the basis
\[
Q_i=r_i-\sum_{m\notin R}\rho_{i,m}\,m\qquad(1\le i\le c),
\]
where the $\rho_{i,m}\in U[1/\Delta]$ are the coefficients in $\beta(r_i)=\sum_{m\notin R}\rho_{i,m}\beta(m)$.
Adjoin independent variables $\lambda(v)$ for the variables $v$ other than $x_0$, and put $\lambda(x_0)=1$.
Impose the $c$ equations $Q_i(\lambda)=0$, and invert the determinant $J$ of the matrix of the partial derivatives of $Q_1(\lambda),\dots,Q_c(\lambda)$ with respect to the coordinates $\lambda(y)$ of the $c$ dependent variables $y$.
Let $P_1$ be the resulting ring.
Over $P_1$ let $\phi\colon W\to P_1$ be the linear form with
\[
\phi(\beta(m))=m(\lambda)\qquad\text{for the quadratic monomials }m\notin R .
\]
Finally put $P=P_1[1/\phi(u_{j_0})]$.

Step 2 (the data).
Over $P$ we have $\phi(\beta(Q))=Q(\lambda)$ for every $Q\in\Sym^2V$.
For the monomials outside $R$ this is the definition of $\phi$.
For a pivot,
\[
\phi(\beta(r_i))=\sum_{m\notin R}\rho_{i,m}\,m(\lambda)=r_i(\lambda)-Q_i(\lambda)=r_i(\lambda).
\]
Put $w=u_{j_0}/\phi(u_{j_0})$.
Then $\phi(w)=1$, and $\mu(w)=0$ because $u_{j_0}$ is inactive.
The elements $u_j-\phi(u_j)w$ with $j\ne j_0$ form a basis of $\ker\phi$.
This proves (ii).
In the quotient by $Pw$ the images of $x_1,\dots,x_e$ and of the $u_j$ with $j\ne j_0$ are bases of the first layer and of the quadratic layer, and $x_iu_j$ is unchanged.
So the quotient is normalized with active rank $k$, of type $(1,e,h-1,1)$, which is (iii).

Step 3 (flatness).
The ring $P$ is obtained from $U$ by a localization, by adjoining the $e-1-c$ variables $\lambda(v)$ for the variables $v$ that are neither $x_0$ nor dependent, by adjoining the $c$ coordinates of the dependent variables subject to $c$ equations whose Jacobian determinant is inverted, and by a further localization.
The third step gives a standard smooth algebra of relative dimension zero, which is \'etale and in particular flat \cite{Stacks}.
Localizations and polynomial rings are flat.
So $P$ is flat over $U$.

Step 4 (an explicit point).
Let $F$ be an algebraically closed field.
We construct a normalized law over $F$, that is, a point of $\mathcal N_{e,h,k}(F)$, and a point of $\Spec P$ over it.
Let $K\subseteq S_2$ be the span of $Q^0_1,\dots,Q^0_c$, and let $\lambda^0$ be the linear form of \cref{app:PB3:lem5}, with some $a\in F$ different from $0$ and $-1$, or of \cref{app:PB3:lem6}.
In the first case let $\Phi^0$ be the linear form on $S_3$ that is $1$ on the cubes $x_i^3$ with $i\le k$ and $0$ on all other cubic monomials.
In the second case let $\Phi^0$ be the form of \cref{app:PB3:lem6}(iv).
In both cases $\Phi^0$ vanishes on the cubic consequences of $Q^0_1,\dots,Q^0_c$ and $q^0$, the linear forms $\theta_i\colon Q\mapsto\Phi^0(x_iQ)$ with $i\le k$ are linearly independent, and $\Phi^0(x_iQ)=0$ for $i>k$ and all $Q$.
In the first case this holds because $\theta_i(Q)$ is the coefficient of $x_i^2$ in $Q$, and by \cref{app:PB3:lem5}(iv).
In the second case $k=e$, and it is \cref{app:PB3:lem6}(iv).

Put $W^0=S_2/K$, of dimension $h$.
The forms $\theta_1,\dots,\theta_k$ vanish on $K$ and define linearly independent forms on $W^0$.
Choose $u_1,\dots,u_k\in W^0$ with $\theta_i(u_j)=\delta_{ij}$.
The common kernel $N$ of the $\theta_i$ in $W^0$ has dimension $h-k$.
It contains the class of $q^0$, because $\Phi^0$ vanishes on the cubic consequences of $q^0$, and this class is not zero, because $q^0\notin K$.
Choose a basis $u_{k+1},\dots,u_h$ of $N$ in which $u_{j_0}$ is the class of $q^0$.
On $F1\oplus S_1\oplus W^0\oplus F\ell$ let the product of two elements of $S_1$ be the class of their product in $W^0$, and let $x\cdot w=\Phi^0(x\widetilde w)\,\ell$ for $x\in S_1$ and $w\in W^0$ with representative $\widetilde w\in S_2$.
The cubic array of these data is $\Phi^0$, which is symmetric, so they define a structural law.
In the bases $x_1,\dots,x_e$ and $u_1,\dots,u_h$ it is normalized with active rank $k$.
Its quadratic product is the projection $S_2\to W^0$, with kernel $K$, and its top corrections are zero.

This law is a point of $\mathcal N_{e,h,k}(F)$.
We check that the following values define a point of $\Spec P$ over it.
The element $\Delta$ is not zero at this point, since the monomials outside $R$ map to a basis of $S_2/K$.
The relations $Q_i$ specialize to the $Q^0_i$, by their uniqueness.
Give the coordinates of $\lambda$ the values of $\lambda^0$.
Then $\lambda(x_0)=1$ and $Q_i(\lambda)=0$, and the determinant $J$ is not zero, by parts (i) and (ii) of \cref{app:PB3:lem5} or of \cref{app:PB3:lem6}.
The form $\phi$ specializes to the form $Q\mapsto Q(\lambda^0)$ on $S_2/K$, and its value on $u_{j_0}$ is $q^0(\lambda^0)\ne0$.
So all inverted elements are nonzero, and we have a point of $\Spec P$ with values in $F$.

Step 5 (purity and density).
By Step 4, applied to an algebraic closure of $\F_p$, the ring $P/pP$ is not zero.
It is flat over the domain $U/pU$, so $U/pU\to P/pP$ is injective: a nonzero element of $U/pU$ acts injectively on the flat module $P/pP$, so it does not map to zero.
In the same way $U\to P$ is injective.
The ring $P$ is flat over $U$ and $U$ is torsion-free, so $P$ is torsion-free.
\Cref{src:14.8:lem1} gives the purity, and (i) is proved.
For (iv), let $F$ be algebraically closed.
The ring $P\otimes F$ is not zero by Step 4, and it is flat over the polynomial ring $U\otimes F$, so $U\otimes F\to P\otimes F$ is injective.
The corresponding morphism of affine varieties is therefore dominant, and its image contains a dense open subset of $\mathcal N_{e,h,k}(F)$.
\end{proof}

\paragraph{Charts of structural laws.}
For structural laws that are not normalized there is no single universal law that is defined over a polynomial ring.
The laws with onto quadratic product and independent consequences are covered by finitely many universal laws, one for each choice of pivots, and we now describe them.
We do this for a top layer of any rank $g\ge1$, since the same construction serves in \cref{app:PB3:cleaving-multitop}.

Let $e\ge1$, $g\ge1$ and $c\ge0$, and put $h=D_e-c$.
A chart $\chi=(R,R_3)$ consists of a set $R$ of $c$ quadratic monomials and a set $R_3$ of $ce$ cubic monomials in $x_1,\dots,x_e$.
Let $U^0_\chi$ be the polynomial ring over $\Z$ in the following variables:
\begin{itemize}
\item $\rho_{r,m}$ for $r\in R$ and for the quadratic monomials $m\notin R$;
\item $\Phi_s(f)$ for $1\le s\le g$ and for the cubic monomials $f\notin R_3$;
\item $\tau_s(m)$ for $1\le s\le g$ and for all quadratic monomials $m$.
\end{itemize}
Put $Q_r=r-\sum_{m\notin R}\rho_{r,m}m$ for $r\in R$.
Let $\delta_\chi$ be the minor on the rows $R_3$ of the matrix of the coefficients of the $ce$ cubic forms $x_iQ_r$, and put
\[
U_\chi=U^0_\chi[1/\delta_\chi].
\]
Over $U_\chi$ the equations $\Phi_s(x_iQ_r)=0$, for all $i$ and $r$, form a linear system for the unknown values $\Phi_s(f)$ with $f\in R_3$, and the determinant of this system is $\delta_\chi$.
So they define linear forms $\Phi_1,\dots,\Phi_g$ on the cubic forms, with values in $U_\chi$, that vanish on the forms $x_iQ_r$.

The chart law $C_\chi$ over $U_\chi$ is the free module with basis $1$, $x_1,\dots,x_e$, the elements $w_m$ for the quadratic monomials $m\notin R$, and $\ell_1,\dots,\ell_g$.
Its quadratic product is given by $\beta(m)=w_m$ for $m\notin R$ and $\beta(r)=\sum_{m\notin R}\rho_{r,m}w_m$ for $r\in R$.
Its pairing is $x_i\cdot w_m=\sum_s\Phi_s(x_im)\,\ell_s$, and its top corrections are the $\tau_s$.
For $r\in R$ we get $\mu(\beta(r))(x_i)=\sum_s\Phi_s(x_i(r-Q_r))\ell_s=\sum_s\Phi_s(x_ir)\ell_s$.
So the cubic array of these data is $(\Phi_1,\dots,\Phi_g)$, which is symmetric, and $C_\chi$ is a structural law of type $(1,e,h,g)$ by \cref{sec:src:15.1}.
Its quadratic product is onto, and its quadratic relations are spanned by the $Q_r$.
It has independent consequences, because the unit $\delta_\chi$ is a minor of full size of the multiplication map $V\otimes\ker\beta\to\Sym^3V$.

Over an algebraically closed field $F$ the chart laws for the different charts are parts of one family, which we describe now.
The subspaces $K\subseteq S_2$ of dimension $c$ with $\dim S_1K=ce$ form an open subset of the Grassmannian of all subspaces of dimension $c$ of $S_2$.
Over this open subset, the tuples $\Phi=(\Phi_1,\dots,\Phi_g)$ of linear forms on $S_3$ that vanish on $S_1K$ form a vector bundle of rank $g(C_e-ce)$.
Let
\[
\mathfrak B_{e,c,g}(F)
\]
be the product of the total space of this bundle with the vector space of the linear maps $\tau\colon S_2\to F^g$.
It is an irreducible variety, or it is empty.
A point $(K,\Phi,\tau)$ defines a structural law of type $(1,e,h,g)$ over $F$: the quadratic layer is $S_2/K$, the quadratic product is the projection $S_2\to S_2/K$, the pairing of $x\in S_1$ with the class of $Q$ is $(\Phi_s(xQ))_s$, and the top corrections are $\tau$.
This law has onto quadratic product and independent consequences.
Every structural law of type $(1,e,h,g)$ over $F$ with onto quadratic product and independent consequences, with given bases of its first layer and of its top layer, is isomorphic to the law of exactly one point of $\mathfrak B_{e,c,g}(F)$; one identifies its quadratic layer with $S_2/\ker\beta$.
For a chart $\chi=(R,R_3)$ the $F$-points of $\Spec U_\chi$ correspond to the points $(K,\Phi,\tau)$ for which the quadratic monomials outside $R$ are linearly independent modulo $K$ and the minor on the rows $R_3$ of the cubic consequences of the basis $(Q_r)$ of $K$ is not zero.
The chart law at an $F$-point is the law of the corresponding point, written in the basis of $S_2/K$ formed by the classes $w_m$ of the monomials $m\notin R$.
These points form an open subset $\mathfrak B_\chi$ of $\mathfrak B_{e,c,g}(F)$ with coordinate ring $U_\chi\otimes F$, and every point of $\mathfrak B_{e,c,g}(F)$ lies in some $\mathfrak B_\chi$.
A statement about the generic structural law with onto quadratic product and independent consequences is a statement about the laws in a dense open subset of $\mathfrak B_{e,c,g}(F)$.

\begin{lemma}\label{app:PB3:lem7}
Let $C$ be a structural law of type $(1,e,h,g)$ over a ring $A$, with onto quadratic product and independent consequences, and let $x_1,\dots,x_e$ be a basis of its first layer.
There are elements $f_1,\dots,f_N$ of $A$ that generate the unit ideal such that, for each $\nu$, the law $C\otimes_AA_{f_\nu}$ with a suitable basis of its quadratic layer is the base change of a chart law $C_\chi$ along a homomorphism $U_\chi\to A_{f_\nu}$.
\end{lemma}

\begin{proof}
Let $\mathfrak p$ be a prime of $A$.
The quadratic product is onto over the residue field $\kappa(\mathfrak p)$.
So there is a set $R$ of $c$ quadratic monomials such that the elements $\beta(m)$, $m\notin R$, form a basis of $W\otimes\kappa(\mathfrak p)$.
Let $d\in A$ be the determinant of the matrix that expresses these elements in a basis of $W$; it is not zero at $\mathfrak p$.
Over $A_d$ the elements $w_m=\beta(m)$, $m\notin R$, form a basis of $W$, and $\ker\beta$ is free with basis $Q_r=r-\sum_m\rho_{r,m}m$, where $\beta(r)=\sum_m\rho_{r,m}w_m$.
The kernel of $\beta$ is a direct summand, so the $Q_r$ specialize to a basis of the kernel over $\kappa(\mathfrak p)$.
By the condition of independent consequences the cubic forms $x_iQ_r$ are linearly independent over $\kappa(\mathfrak p)$.
So the matrix of their coefficients has a minor of size $ce$, on a set $R_3$ of rows, that is not zero at $\mathfrak p$.
This minor is an element $d'/d^N$ of $A_d$.
Put $f=dd'$ and $\chi=(R,R_3)$.
Then $f\notin\mathfrak p$, and over $A_f$ the coefficients $\rho_{r,m}$, the values of the components of the cubic array $\mu\beta$ on the cubic monomials outside $R_3$, and the values of the top corrections on the quadratic monomials define a homomorphism $U_\chi\to A_f$.
The law $C\otimes A_f$, in the basis $(w_m)$ of its quadratic layer, has the products of the chart law.
The open sets where such an $f$ is invertible cover $\Spec A$, and finitely many of them suffice.
\end{proof}

Next we say which explicit laws are needed.

\begin{definition}\label{app:PB3:def1}
Let $F$ be an algebraically closed field.
A cleaving witness for $(e,c,g)$ over $F$ consists of quadratic forms $Q_1,\dots,Q_c$ and $q$ in $S_2$, a linear form $\lambda$ on $S_1$, and linear forms $\Phi_1,\dots,\Phi_g$ on $S_3$ with the following properties.
\begin{enumerate}[label=(\alph*)]
\item The $(c+1)e$ cubic consequences of $Q_1,\dots,Q_c,q$ are linearly independent.
\item $Q_i(\lambda)=0$ for all $i$ and $q(\lambda)\ne0$; and there are an index $i_0$ with $\lambda(x_{i_0})\ne0$ and a set $I$ of $c$ indices different from $i_0$ such that the matrix of the partial derivatives $\partial Q_i/\partial x_j$, $j\in I$, evaluated at $\lambda$, is invertible.
\item Each $\Phi_s$ vanishes on the cubic consequences of $Q_1,\dots,Q_c,q$, and the $ge$ linear forms $Q\mapsto\Phi_s(x_iQ)$ on $S_2$ are linearly independent.
\end{enumerate}
\end{definition}

The properties do not change when $Q_1,\dots,Q_c$ are replaced by another basis of their span $K$, when $q$ is changed by an element of $K$ or by a nonzero factor, or when $\lambda$ is multiplied by a nonzero scalar.
For the Jacobian matrix in (b) this holds because, at a common zero of the $Q_i$, a change of basis of $K$ multiplies it by an invertible matrix.
A witness defines a structural law over $F$ with quadratic layer $S_2/K$, pairing given by the $\Phi_s$, and zero top corrections.
Condition (c) says that its pairing $\mu$ is onto $\Hom(V,L)$ and that the class of $q$ is annihilated by $V$.

\begin{proposition}\label{app:PB3:prop4}
Let $e$, $c$, $g$ be such that a cleaving witness for $(e,c,g)$ exists over every algebraically closed field.
Let $\chi$ be a chart with $U_\chi\ne0$.
There are finitely many $U_\chi$-algebras $P_1,\dots,P_N$, with product $P$, that have the following properties.
\begin{enumerate}[label=(\roman*)]
\item Each $P_\nu$ is flat over $U_\chi$.
The map $U_\chi\to P$ is injective, $P$ is torsion-free as an abelian group, the maps $U_\chi/pU_\chi\to P/pP$ are injective for all prime numbers $p$, and $U_\chi\subset P$ is pure as an inclusion of abelian groups.
\item For each $\nu$ the law $C_\chi\otimes P_\nu$ carries data $\lambda$, $\phi$, $w$ as in \cref{src:15.2:lem1}, with $\ker\phi$ free.
Its quotient by $P_\nu w$ is a structural law of type $(1,e,h-1,g)$ with onto quadratic product and independent consequences, and the pairing of this quotient is onto $\Hom(V,L)$.
\item For every algebraically closed field $F$ with $U_\chi\otimes F\ne0$, the images of the $F$-points of the schemes $\Spec P_\nu$ together form a dense subset of the set of $F$-points of $\Spec U_\chi$.
\end{enumerate}
\end{proposition}

A single ring $P_\nu$ would not do, because a law of the chart can carry data only for some choices of the coordinates and minors that enter the construction.
The proof takes all choices at once.
That the resulting product is not zero modulo $p$ follows from the witness in characteristic $p$, which may lie in a different chart, and from the fact that all charts are open subsets of one irreducible variety.

\begin{proof}
Write $U=U_\chi$ and $\chi=(R,R_3)$, and let $C=C_\chi$, with its basis $(w_m)_{m\notin R}$ of $W$ and its relations $Q_r$, $r\in R$.

Step 1 (construction).
An index $\nu$ consists of the following choices: an index $i_0\in\{1,\dots,e\}$; a set $I$ of $c$ indices different from $i_0$; a set $\Pi$ of $ge$ quadratic monomials outside $R$; a quadratic monomial $j_0$ outside $R\cup\Pi$; and a set $\Gamma$ of $(c+1)e$ cubic monomials.
There are finitely many indices.
For an index $\nu$ the ring $P_\nu$ is built from $U$ as follows.
\begin{enumerate}[label=(\arabic*)]
\item Adjoin independent variables $\lambda_i$ for $i\notin I\cup\{i_0\}$, and independent variables $s_m$ for the quadratic monomials $m$ outside $R\cup\Pi\cup\{j_0\}$.
Put $\lambda_{i_0}=1$.
\item Adjoin variables $\lambda_i$ for $i\in I$, impose the $c$ equations $Q_r(\lambda)=0$, $r\in R$, and invert the determinant of the matrix of the partial derivatives of the polynomials $Q_r(\lambda)$ with respect to the $\lambda_i$, $i\in I$.
Here $\lambda$ is the linear form on $V$ with $\lambda(x_i)=\lambda_i$.
\item Invert the minor $\pi_\Pi$, on the columns $m\in\Pi$, of the matrix with entries $\Phi_s(x_im)$, whose rows are indexed by the pairs $(s,i)$ and whose columns are indexed by the quadratic monomials $m\notin R$.
This is the matrix of the pairing $\mu$ in the basis $(w_m)$.
For each quadratic monomial $m$ outside $R\cup\Pi$ let $(\xi_{m,m'})_{m'\in\Pi}$ be the solution of the system $\Phi_s(x_im)=\sum_{m'\in\Pi}\xi_{m,m'}\Phi_s(x_im')$, and put $k_m=w_m-\sum_{m'}\xi_{m,m'}w_{m'}$.
Then $\mu(k_m)=0$, and the $w_{m'}$ with $m'\in\Pi$ together with the $k_m$ form a basis of $W$.
\item Put
\[
w_0=k_{j_0}+\sum_ms_m\,k_m ,
\]
the sum being over the quadratic monomials outside $R\cup\Pi\cup\{j_0\}$.
Let $\phi$ be the linear form on $W$ with $\phi(w_m)=m(\lambda)$ for all $m\notin R$, and invert $\phi(w_0)$.
\item Write $w_0=\sum_{m\notin R}t_mw_m$ and put $q_0=\sum_{m\notin R}t_mm$, so that $\beta(q_0)=w_0$.
Invert the minor, on the rows $\Gamma$, of the matrix of the coefficients of the $(c+1)e$ cubic forms $x_iQ_r$ and $x_iq_0$.
\end{enumerate}
Let $P_1,\dots,P_N$ be those of the rings so obtained that are not zero.
Each of them arises from $U$ by adjoining variables, by a standard smooth extension of relative dimension zero in step (2), and by localizations.
So each $P_\nu$ is flat over $U$, as in Step 3 of the proof of \cref{app:PB3:prop3}.

Step 2 (the data).
Over $P_\nu$ we have $\phi(\beta(Q))=Q(\lambda)$ for all $Q$.
For the monomials outside $R$ this is the definition of $\phi$, and for $r\in R$ it follows from $Q_r(\lambda)=0$, as in Step 2 of the proof of \cref{app:PB3:prop3}.
Put $w=w_0/\phi(w_0)$.
Then $\phi(w)=1$ and $\mu(w)=0$.
In the basis of $W$ found in (3) the vector $k_{j_0}$ can be replaced by $w_0$, in which it has coefficient $1$.
Subtracting from the other basis vectors $b$ the multiples $\phi(b)w$ we obtain a basis of $\ker\phi$.
So $\ker\phi$ is free.

The quotient by $P_\nu w$ is a structural law of type $(1,e,h-1,g)$ by \cref{src:15.2:lem1}.
Its quadratic product is the composite of $\beta$ with the projection $W\to W/P_\nu w$, so it is onto.
An element $Q$ of $\Sym^2V$ lies in its kernel if and only if $\beta(Q)=tw_0$ for some $t$, that is, if and only if $Q-tq_0\in\ker\beta$.
So the quadratic relations of the quotient form a free module with basis $Q_r$, $r\in R$, and $q_0$.
The minor inverted in (5) is a minor of full size of the multiplication map from the tensor product of $V$ with this module to $\Sym^3V$.
Hence the quotient has independent consequences.
The pairing of the quotient is induced by $\mu$, and the images of the $w_{m'}$, $m'\in\Pi$, are part of a basis of the quotient of $W$ on which it has the invertible matrix of (3).
So it is onto.
This proves (ii).

Step 3 (good points).
Let $F$ be an algebraically closed field, and write $\mathfrak B(F)$ for the variety $\mathfrak B_{e,c,g}(F)$ defined before \cref{app:PB3:lem7}.
It is not empty, since a witness exists over $F$, so it is irreducible.
For every chart $\chi'$ the points of $\Spec U_{\chi'}$ with values in $F$ form the open subset $\mathfrak B_{\chi'}$ of $\mathfrak B(F)$.

We call a point $(K,\Phi,\tau)$ of $\mathfrak B(F)$ good if there are $q\in S_2$ and a linear form $\lambda$ on $S_1$ such that a basis of $K$, together with $q$, $\lambda$ and $\Phi$, is a cleaving witness.
We make two observations.

Firstly, the image in $\mathfrak B_\chi$ of an $F$-point of $\Spec P_\nu$ is good, and this holds for every chart.
Indeed, the values of $\lambda$ and $q_0$ at this point satisfy the conditions of \cref{app:PB3:def1}: (a) holds by (5); in (b) we have $Q_r(\lambda)=0$ by (2), $q_0(\lambda)=\phi(w_0)\ne0$ by (4), and the Jacobian condition by (2), with the index $i_0$ and the set $I$ of $\nu$; and (c) holds by (3) and because $\mu(w_0)=0$.

Secondly, every good point of $\mathfrak B_\chi$ is the image of an $F$-point of $\Spec P_\nu$ for some index $\nu$, and this too holds for every chart.
Let $(K,\Phi,\tau)\in\mathfrak B_\chi$ be good, with $q$ and $\lambda$.
The Jacobian condition does not depend on the basis of $K$, so it holds for the basis $(Q_r)$ of the chart, with some $i_0$ and $I$.
Multiply $\lambda$ by a scalar so that $\lambda(x_{i_0})=1$.
By (c) the pairing matrix of (3) has rank $ge$, so one of its minors $\pi_\Pi$ is not zero.
The class of $q$ in $W=S_2/K$ is annihilated by $V$ and is not zero.
In terms of the basis $(k_m)$ of the kernel of $\mu$ it has a nonzero coefficient, at some $k_{j_0}$.
Divide $q$ by this coefficient, and let the $s_m$ be the other coefficients.
Then $w_0$ is the class of $q$, and $\phi(w_0)=q(\lambda)\ne0$.
The form $q_0$ of (5) differs from $q$ by an element of $K$, so the cubic consequences of the $Q_r$ and of $q_0$ are independent, and one of the minors in (5) is not zero.
These values define an $F$-point of $\Spec P_\nu$ for $\nu=(i_0,I,\Pi,j_0,\Gamma)$.

Step 4 (the good points are dense).
Take a cleaving witness $(Q^0_i,q^0,\lambda^0,\Phi^0)$ over $F$ and let $b^0=(K^0,\Phi^0,0)$ be the corresponding point of $\mathfrak B(F)$.
It lies in $\mathfrak B_{\chi_0}$ for some chart $\chi_0$, and it is good.
Apply the construction of Step 1 to the chart $\chi_0$.
By the second observation, $b^0$ is the image of an $F$-point of one of the resulting rings, say $P^0$.
So $P^0\otimes F$ is not zero.
It is flat over the domain $U_{\chi_0}\otimes F$, hence the map $U_{\chi_0}\otimes F\to P^0\otimes F$ is injective and the morphism $\Spec(P^0\otimes F)\to\mathfrak B_{\chi_0}$ is dominant.
Its image contains a nonempty open subset $\mathcal O$ of $\mathfrak B_{\chi_0}$, and by the first observation all points of $\mathcal O$ are good.

Now suppose $U_\chi\otimes F\ne0$, so that $\mathfrak B_\chi$ is not empty.
Since $\mathfrak B(F)$ is irreducible, $\mathcal O\cap\mathfrak B_\chi$ is a dense open subset of $\mathfrak B_\chi$.
Its points are good, and by the second observation they are images of $F$-points of the rings $P_\nu$.
This proves (iii).
It also shows that $P_\nu\otimes F\ne0$ for some $\nu$.

Step 5 (purity).
Let $p$ be a prime number.
If $U/pU=0$ there is nothing to prove.
Otherwise $U/pU$ is a domain, being a localization of a polynomial ring over $\F_p$.
By Step 4, applied to an algebraic closure $F$ of $\F_p$, some $P_\nu/pP_\nu$ is not zero.
It is flat over $U/pU$, so $U/pU\to P_\nu/pP_\nu$ is injective, and then so is $U/pU\to P/pP$.
The ring $U$ is a nonzero localization of a polynomial ring over $\Z$, so it is a domain and $U/pU\ne0$ for some $p$.
Hence some $P_\nu$ is not zero, and $U\to P_\nu$ is injective by flatness.
The rings $P_\nu$ are torsion-free, being flat over $U$.
\Cref{src:14.8:lem1} gives the purity of $U\subset P$.
\end{proof}

For one top direction the witnesses are those of \cref{app:PB3:lem5,app:PB3:lem6}.

\begin{lemma}\label{app:PB3:lem8}
A cleaving witness for $(e,c,1)$ exists over every algebraically closed field $F$ in the following cases: $e\ge2$ and $0\le c\le e-2$; and $e\ge5$ and $c=e-1$.
\end{lemma}

\begin{proof}
Name the variables $x_0,y_1,\dots,y_{e-1}$.
In the first case take the forms $Q_1,\dots,Q_c$, $q$ and $\lambda$ of \cref{app:PB3:lem5}, and let $\Phi_1$ be the linear form on $S_3$ that is $1$ on the cubes of the variables and $0$ on the other cubic monomials.
Conditions (a) and (b) of \cref{app:PB3:def1} are parts (iii), (i) and (ii) of that lemma, with $x_0$ in the role of $x_{i_0}$ and $y_1,\dots,y_c$ as the variables of $I$.
The form $\Phi_1$ vanishes on the consequences by part (iv).
For a variable $v$ the form $Q\mapsto\Phi_1(vQ)$ is the coefficient of $v^2$ in $Q$, so these $e$ forms are independent.
In the second case take the data of \cref{app:PB3:lem6}, with the form $\Phi$ of its part (iv).
\end{proof}

\paragraph{Monotonicity.}
The results of this subsection combine to the following theorem.
We state it in terms of $h=D_e-c$: the type $(1,e,h,1)$ has $c$ quadratic relations and the type $(1,e,h-1,1)$ has $c+1$.

\begin{theorem}\label{app:PB3:thm1}
Let $e\ge2$ and $0\le c\le e-2$, and put $h=D_e-c$.
\begin{enumerate}[label=(\roman*)]
\item Let $1\le k\le e$.
If every normalized law of type $(1,e,h-1,1)$ with active rank $k$ has optimal multiplication rate over every nonzero commutative ring, then so has every normalized law of type $(1,e,h,1)$ with active rank $k$.
\item Let $1\le k\le e$, and let $F$ be an algebraically closed field.
If every normalized law of type $(1,e,h-1,1)$ with active rank $k$ over $F$ is smoothable, then so is every normalized law of type $(1,e,h,1)$ with active rank $k$ over $F$.
\item If every structural law of type $(1,e,h-1,1)$ with onto quadratic product and independent consequences has optimal multiplication rate over every nonzero commutative ring, then so has every structural law of type $(1,e,h,1)$ with onto quadratic product and independent consequences.
The same implication holds for smoothability over an algebraically closed field.
\item Let $e\ge5$ and $c=e-1$.
Then (i) and (ii) hold for the full active rank $k=e$, and (iii) holds.
\end{enumerate}
\end{theorem}

In (i) and (ii) the active rank is the same on both sides, and in (iii) the hypotheses on the quadratic product are the same on both sides.
By induction, a positive result for some number $c_1\le e-1$ of relations implies the positive results for all smaller numbers of relations, with the same embedding dimension.
If $e\ge5$ this is also true for $c_1=e$, for normalized laws of full active rank and for structural laws with onto quadratic product and independent consequences.
For $c=e-1$ and an active rank $k<e$ we make no statement.
We make none for $c\ge e$ either: a general system of $e$ or more quadratic forms in $e$ variables has no common zero other than zero, so a law with at least $e$ quadratic relations carries no data $\lambda$ in general.

\begin{proof}
(i) Let $U\to P$ be as in \cref{app:PB3:prop3}.
The law $C_U\otimes P$ carries cleaving data, and its quotient is a normalized law of type $(1,e,h-1,1)$ with active rank $k$.
By hypothesis the base change of this quotient to the nonzero ring $P[t,t^{-1}]$ has optimal rate.
\Cref{app:PB3:lem2}(i) shows that $C_U\otimes P$ has rate at most $n=e+h+2$ over $P$.
Since $U\subset P$ is pure as an inclusion of abelian groups, \cref{src:2.5} gives the same bound for $C_U$ over $U$.
Every normalized law of type $(1,e,h,1)$ with active rank $k$ over a ring $A$ is a base change of $C_U$, and base change does not increase the asymptotic rank.
The lower bound is \eqref{eq:src:4.1}.

(ii) Let $b\in\mathcal N_{e,h,k}(F)$ be the image of an $F$-point of $\Spec P$.
The law $C_b$ over $F$ that belongs to $b$ carries cleaving data with values in $F$, and its quotient is a normalized law of type $(1,e,h-1,1)$ with active rank $k$ over $F$, which is smoothable by hypothesis.
So $C_b$ is smoothable, by \cref{app:PB3:lem2}(ii).
The structure constants of $C_b$ in the basis $1,x_1,\dots,x_e,u_1,\dots,u_h,\ell$ are coordinates of $b$, and $S_n(F)$ is closed.
So the points $b$ for which $C_b$ is smoothable form a closed subset of $\mathcal N_{e,h,k}(F)$.
It contains a dense subset by \cref{app:PB3:prop3}(iv), hence it is the whole space.

(iii) Let $C$ be a structural law of type $(1,e,h,1)$ over $A$ with onto quadratic product and independent consequences, and let $f_1,\dots,f_N$ be as in \cref{app:PB3:lem7}.
Fix $\nu$, let $\chi$ be the chart that belongs to $f_\nu$, and let $U_\chi\to P=\prod_jP_j$ be as in \cref{app:PB3:prop4}; the witnesses that this proposition requires exist by \cref{app:PB3:lem8}.
For each $j$ the law $C_\chi\otimes P_j$ carries cleaving data, and its quotient is a structural law of type $(1,e,h-1,1)$ with onto quadratic product and independent consequences.
By hypothesis and by \cref{app:PB3:lem2}(i) the law $C_\chi\otimes P_j$ has rate at most $n$ over $P_j$.
A tensor over a finite product of rings is a tuple of tensors over the factors, and its asymptotic rank is the largest of their asymptotic ranks, as in the proof of \cref{src:3.3}: decompositions of a power over the factors can be padded with zero terms to the same length and combined coordinate by coordinate.
So $C_\chi\otimes P$ has rate at most $n$ over $P$, and \cref{src:2.5} gives rate at most $n$ for $C_\chi$ over $U_\chi$.
By base change $C\otimes A_{f_\nu}$ has rate at most $n$ over $A_{f_\nu}$.
The ring $\prod_\nu A_{f_\nu}$ is faithfully flat over $A$, because the $f_\nu$ generate the unit ideal.
So $A\to\prod_\nu A_{f_\nu}$ is pure, and \cref{src:2.4}, with the remark on finite products once more, gives rate at most $n$ for $C$ over $A$.
The lower bound is \eqref{eq:src:4.1}.

For smoothability, let $C$ be a structural law of type $(1,e,h,1)$ over $F$ with onto quadratic product and independent consequences.
It is the chart law at an $F$-point of $\Spec U_\chi$ for some chart $\chi$, that is, at a point of $\mathfrak B_\chi$.
The structure constants of the chart law are regular functions on $\mathfrak B_\chi$, so the points of $\mathfrak B_\chi$ whose chart law is smoothable form a closed subset.
By \cref{app:PB3:prop4}(ii) and \cref{app:PB3:lem2}(ii) it contains the images of the $F$-points of the $P_j$, and these are dense by \cref{app:PB3:prop4}(iii).
So it is all of $\mathfrak B_\chi$.

(iv) The proofs are the same.
\Cref{app:PB3:prop3} includes the case $e\ge5$, $k=e$, $c=e-1$, and \cref{app:PB3:lem8} includes the case $e\ge5$, $c=e-1$.
\end{proof}

\begin{remark}\label{app:PB3:rem1}
The quotient laws that occur in the proofs of the smoothability statements are local algebras whose radical Hilbert function is their type.
In \cref{app:PB3:prop3} the quadratic product of $C_U\otimes P$ is onto, because $\Delta$ is inverted, and so is that of the quotient.
By the remarks before \cref{app:PB3:prop2}, the quotient at an $F$-point is therefore a local algebra with Hilbert function $(1,e,h-1,1)$ and pairing rank $k$.
In \cref{app:PB3:prop4} the quotient has onto quadratic product and a pairing that is onto $\Hom(V,L)$, so that its top layer is spanned by products of three elements of $V$.
Hence in the smoothability statements of \cref{app:PB3:thm1} it is enough to assume that the local algebras over $F$ with radical Hilbert function $(1,e,h-1,1)$ are smoothable, in (ii) those with pairing rank $k$.
\end{remark}

\subsubsection{The negative range}\label{sec:app:PB3:negrange}

We prove part (vi) of \cref{src:15.2}.
The count of \cref{app:PB3:prop2} is evaluated at the full active rank $k=e$ and at the smallest value $c_0=\lfloor2e/3\rfloor+3$ of the range.
There it is nonnegative for $e\ge37$, and it is zero for $e=37$.
The statement for the larger values of $c$ follows from \cref{app:PB3:thm1}: if all laws with $c+1$ relations were smoothable, all laws with $c$ relations would be.

For $k=e$ and $h=D_e-c$ the difference between the left side and the right side of \eqref{eq:PB3:count} is
\begin{equation}\label{eq:PB3:delta}
\Delta(e,c)=e+C_e-1+(D_e-c-e+1)\,c-e\,(e+D_e-c+2).
\end{equation}

\begin{lemma}\label{app:PB3:lem9}
\begin{enumerate}[label=(\roman*)]
\item $\Delta(e,c)=-c^2+c\,(D_e+1)+C_e-1-e\,(e+D_e+1)$, and $\Delta(e,c+1)-\Delta(e,c)=D_e-2c$.
\item If $c=2e/3+s$, then
\[
\Delta(e,c)=-\frac{10}{9}\,e^2+s\Bigl(\frac{e^2}{2}-\frac{5e}{6}+1\Bigr)-s^2-1 .
\]
\item For $c_0=\lfloor2e/3\rfloor+3$ the value $\Delta(e,c_0)$ is
\[
\frac{7e^2-45e-126}{18},\qquad\frac{(e-37)(e+2)}{18},\qquad\frac{2e^2-20e-49}{9}
\]
according as $e$ is congruent to $0$, $1$ or $2$ modulo $3$.
For $e\ge37$ it is nonnegative, and it is zero only for $e=37$.
\end{enumerate}
\end{lemma}

\begin{proof}
(i) Expanding \eqref{eq:PB3:delta} we get
\[
\Delta(e,c)=C_e-1-e-e^2-eD_e+c\,(D_e-c-e+1)+ec ,
\]
which is the first formula.
The second follows, since $-(c+1)^2+c^2=-2c-1$.

(ii) Substitute $c=2e/3+s$ in (i).
The coefficient of $s$ is $D_e+1-4e/3=e^2/2-5e/6+1$, and the coefficient of $s^2$ is $-1$.
The terms without $s$ are
\[
-\frac{4e^2}{9}+\frac{2e}{3}\Bigl(\frac{e^2}{2}+\frac e2+1\Bigr)+\frac{e^3+3e^2+2e}{6}-1-e^2-\frac{e^3+e^2}{2}-e=-\frac{10}{9}\,e^2-1 .
\]

(iii) For $e\equiv0,1,2$ modulo $3$ we have $\lfloor2e/3\rfloor=2e/3,\ (2e-2)/3,\ (2e-1)/3$, so $s=3,\ 7/3,\ 8/3$.
With these values (ii) gives
\begin{align*}
-\frac{10e^2}{9}+\frac{3e^2}{2}-\frac{5e}{2}+3-9-1&=\frac{7e^2-45e-126}{18},\\
-\frac{10e^2}{9}+\frac{7e^2}{6}-\frac{35e}{18}+\frac73-\frac{49}{9}-1&=\frac{e^2-35e-74}{18},\\
-\frac{10e^2}{9}+\frac{4e^2}{3}-\frac{20e}{9}+\frac83-\frac{64}{9}-1&=\frac{2e^2-20e-49}{9},
\end{align*}
and $e^2-35e-74=(e-37)(e+2)$.
The first numerator is positive for $e\ge9$ and the third for $e\ge13$.
The second is positive for $e>37$ and zero for $e=37$.
\end{proof}

For $e=37$ we have $c_0=27$, $D_e=703$ and $C_e=9139$, and both sides of \eqref{eq:PB3:count} are equal to $26455$.
At this point the family of local algebras and the algebras of $n$ distinct points give sets of the same dimension, and the conclusion rests on the case of equality in \cref{app:PB3:prop1}.

The next statement is the propagation of nonsmoothability from $c$ to $c+1$ relations.
It holds for every active rank and does not depend on the count.

\begin{corollary}\label{app:PB3:cor2}
Let $e\ge2$, $1\le k\le e$ and $0\le c\le e-2$; or let $e\ge5$, $k=e$ and $c=e-1$.
Put $h=D_e-c$, and let $F$ be an algebraically closed field.
Suppose that some normalized law of type $(1,e,h,1)$ with active rank $k$ over $F$ is not smoothable.
Then the normalized laws of type $(1,e,h-1,1)$ with active rank $k$ over $F$ whose bilinear multiplication tensor has border rank greater than their length $e+h+1$ form a dense open subset of $\mathcal N_{e,h-1,k}(F)$.
These laws are not smoothable, and their multiplication tensors of every order have border rank greater than $e+h+1$.
\end{corollary}

\begin{proof}
Write $\mathcal N=\mathcal N_{e,h-1,k}(F)$ and $n'=e+h+1$.
By parts (ii) and (iv) of \cref{app:PB3:thm1}, not all laws in $\mathcal N$ are smoothable.
The smoothable laws form a closed subset of $\mathcal N$, because $S_{n'}(F)$ is closed and the structure constants of a normalized law are coordinates on $\mathcal N$.
So the laws that are not smoothable form a nonempty open subset $\mathcal N'$.

We pass to border rank by \cref{app:PB3:cor1}, and for this we need laws with a frame.
Let $\mathcal N^{\circ}$ be the open subset of $\mathcal N$ of the laws with onto quadratic product.
It is not empty, since $k\le e\le h-1\le D_e$: take for the active part of the quadratic product the array with $\beta^i_{ii}=1$ for $i\le k$ and all other entries zero, so that the component of $x_ax_b$ along $u_i$ is $1$ for the monomial $x_i^2$ and $0$ for all others, and let the components along $u_{k+1},\dots,u_{h-1}$ be $1$ on $h-1-k$ further distinct monomials, one for each, and $0$ elsewhere.
By the remarks before \cref{app:PB3:prop2}, a law in $\mathcal N^{\circ}$ is a local algebra with Hilbert function $(1,e,h-1,1)$ whose radical is generated by $x_1,\dots,x_e$.
The square of its radical is then spanned, modulo the cube, by quadratic monomials in the $x_i$, and the cube is spanned by one cubic monomial.
So there is a set $\mathcal B$, formed by $1$, the variables, $h-1$ quadratic monomials and one cubic monomial, for which $(x_1,\dots,x_e)$ is a frame.
For each of the finitely many sets $\mathcal B$ of this form, the laws for which $(x_1,\dots,x_e)$ is a frame for $\mathcal B$ form an open subset $\mathcal N_{\mathcal B}$, and these subsets cover $\mathcal N^{\circ}$.
Choose $\mathcal B$ such that $\mathcal N_{\mathcal B}$ is not empty.

The affine space $\mathcal N$ is irreducible, so the nonempty open subsets $\mathcal N'$ and $\mathcal N_{\mathcal B}$ meet.
A law in their intersection has a frame and is not smoothable, so by \cref{app:PB3:cor1} its bilinear multiplication tensor has border rank greater than $n'$.
The laws whose tensor has border rank at most $n'$ form a closed subset of $\mathcal N$, which is therefore not all of $\mathcal N$.
Its complement is open and dense.
A law in the complement is not smoothable by \cref{src:4.1:lem2}, and its multiplication tensors of higher order have border rank greater than $n'$ because they restrict to the bilinear one.
\end{proof}

\begin{theorem}\label{app:PB3:negative}
Let $e\ge37$ and $\lfloor2e/3\rfloor+3\le c\le e$.
Put $h=D_e-c$ and $n=e+h+2$, and let $F$ be an algebraically closed field of any characteristic.
The normalized laws of type $(1,e,h,1)$ with full active rank $e$ over $F$ whose bilinear multiplication tensor has border rank greater than $n$ form a dense open subset of the affine space $\mathcal N_{e,h,e}(F)$ of all such laws.
The laws in this subset are not smoothable, and their multiplication tensors of every order have border rank greater than $n$.
\end{theorem}

This is part (vi) of \cref{src:15.2}.
In the range of the theorem $h\ge D_e-e\ge e$, so that the full active rank is $e$.
The generic law of the theorem has onto quadratic product, hence it is a local algebra with radical Hilbert function $(1,e,D_e-c,1)$.
The theorem is a statement about border rank at exponent one.
It does not compare the asymptotic rank of these laws with their length.

\begin{proof}
Put $c_0=\lfloor2e/3\rfloor+3$.
By \cref{app:PB3:lem9}(iii) the inequality \eqref{eq:PB3:count} holds for $k=e$ and $h=D_e-c_0$.
So \cref{app:PB3:prop2} gives the theorem for $c=c_0$.
In particular some normalized law of type $(1,e,D_e-c_0,1)$ with active rank $e$ is not smoothable.

Now let $c_0\le c<e$ and suppose that some normalized law of type $(1,e,D_e-c,1)$ with active rank $e$ is not smoothable.
Since $e\ge5$, \cref{app:PB3:cor2} applies to $c$, both for $c\le e-2$ and for $c=e-1$.
It gives the assertions of the theorem for $c+1$, and in particular a normalized law of type $(1,e,D_e-c-1,1)$ with active rank $e$ that is not smoothable.
By induction the theorem holds for all $c$ with $c_0\le c\le e$.
\end{proof}

\begin{remark}\label{app:PB3:rem3}
The count itself also applies at the larger values of $c$.
By \cref{app:PB3:lem9}(i) we have $\Delta(e,c+1)-\Delta(e,c)=D_e-2c$, and this is positive for $c<e$.
Hence $\Delta(e,c)>0$ for $c_0<c\le e$ when $e\ge37$, and \cref{app:PB3:prop2} gives the statement of \cref{app:PB3:negative} at each of these values of $c$ directly.
The equality at $(e,c)=(37,27)$ is the only case in the range of the theorem in which the two dimensions coincide.
The propagation by \cref{app:PB3:cor2} is a second proof for $c>c_0$.
It uses the count only at $c_0$.
\end{remark}

\subsubsection{Several top directions}\label{app:PB3:cleaving-multitop}

The cleaving deformation works for a top layer of any rank $g$, and so does the construction of \cref{app:PB3:prop4}.
What changes with $g$ is the explicit law that is needed in every characteristic.
Its pairing must be onto $\Hom(V,L)$, a space of dimension $ge$, so we need $g$ cubic forms whose $ge$ contractions are linearly independent, and they must vanish on the cubic consequences of the quadratic relations.
For one top direction a single form sufficed, the sum of the cubes of the coordinates or the form of \cref{app:PB3:lem6}.
For several top directions we build the forms from several divisions of the variables into blocks, as in \cref{app:PB3:lem4}, and we need the divisions to have no pair of variables in a common block.
Such divisions exist when the number of variables is large compared with $g$, and this is why the embedding dimension has to be larger than for one top direction.
At the end of the subsection we use the count of \cref{app:PB3:prop1} to obtain a range of generic nonsmoothability for two top directions.

\paragraph{Divisions without common pairs.}
For a division of a set into blocks, we call two elements that lie in the same block an internal pair of the division.

\begin{lemma}\label{app:PB3:lem10}
Let $Z$ be a finite set with $r$ elements.
\begin{enumerate}[label=(\roman*)]
\item If $r\ge8$, then $r$ is a sum of numbers $3$ and $5$ in which $5$ occurs at most twice.
\item Let $\Gamma$ be a graph with vertex set $Z$ in which every vertex has at most $\Delta_\Gamma$ neighbours, and suppose that $r\ge8$ and $r>9\Delta_\Gamma+5$.
For every way of writing $r$ as in (i) there is a division of $Z$ into blocks of these sizes such that no edge of $\Gamma$ is an internal pair.
\item Let $a\ge1$, and suppose that $r\ge8$ and $r>36(a-1)+5$.
Then there are $a$ divisions of $Z$ into blocks of sizes $3$ and $5$ such that no pair of elements is an internal pair of two of them.
Each of these divisions has at most $2r$ internal pairs.
\item If $r\ge20$, there are two divisions of $Z$ into blocks of sizes $3$ and $5$ that have no internal pair in common.
\end{enumerate}
\end{lemma}

Part (iv) gives two divisions under a much weaker condition than (iii) with $a=2$.
Its proof builds the two divisions together, from a bipartite graph.

\begin{proof}
(i) Write $r=3t$, $r=3t+5$ or $r=3t+10$ according as $r$ is congruent to $0$, $2$ or $1$ modulo $3$.
For $r\ge8$ the number $t$ is a nonnegative integer.

(ii) Among the divisions of $Z$ into blocks of the given sizes, choose one for which the number of edges of $\Gamma$ that are internal pairs is as small as possible.
Suppose that this number is not zero, and let $u$ be an endpoint of such an edge, in the block $B$.
Let $X_1$ be the union of the blocks that contain a neighbour of $u$, and let $X_2$ be the set of the neighbours of the elements of $B\setminus\{u\}$.
There are at most $\Delta_\Gamma$ blocks in $X_1$, each with at most five elements, so $X_1$ has at most $5\Delta_\Gamma$ elements, and $X_2$ has at most $4\Delta_\Gamma$ elements.
Since $r>9\Delta_\Gamma+5$, there is an element $v$ of $Z$ that lies neither in $X_1$ nor in $X_2$ nor in $B$.
Let $B'$ be its block, and exchange $u$ and $v$: replace $B$ by $(B\setminus\{u\})\cup\{v\}$ and $B'$ by $(B'\setminus\{v\})\cup\{u\}$.
The sizes of the blocks do not change.
Since $v\notin X_2$, the new block $(B\setminus\{u\})\cup\{v\}$ contains no edge through $v$.
Since $v\notin X_1$, the block $B'$ contains no neighbour of $u$, so the new block $(B'\setminus\{v\})\cup\{u\}$ contains no edge through $u$.
So the edges of $\Gamma$ that are internal pairs of the new division are among those of the old one, and the edges from $u$ to $B\setminus\{u\}$, of which there is at least one, are no longer internal pairs.
This contradicts the choice of the division.

(iii) We construct the divisions one after the other.
The first exists by (i).
Suppose that $1<j\le a$ and that $j-1$ divisions without common internal pairs have been found.
Let $\Gamma$ be the graph whose edges are the internal pairs of these divisions.
An element lies in one block of each division, and this block has at most four other elements, so $\Gamma$ has maximal degree at most $4(j-1)$.
Since $9\cdot4(j-1)+5\le36(a-1)+5<r$, part (ii) gives a $j$th division with no internal pair in common with the earlier ones.
A block of size $3$ has three internal pairs and a block of size $5$ has ten, so a division into such blocks has at most two internal pairs for each element of $Z$.

(iv) By (i) write $r=d_1+\dots+d_N$ with $d_i\in\{3,5\}$ and at most two of the $d_i$ equal to $5$.
Then $r\le3N+4$, so $N\ge(r-4)/3$, and $N\ge6$ because $r\ge20$.
Suppose we have a set $E$ of $r$ distinct pairs $(i,j)$ with $1\le i,j\le N$ such that every $i$ occurs as the first entry of exactly $d_i$ pairs of $E$ and every $j$ as the second entry of exactly $d_j$ pairs of $E$.
Label the elements of $Z$ by the pairs of $E$.
The first division groups the elements whose labels have the same first entry, and the second division groups those whose labels have the same second entry.
Both have blocks of the sizes $d_1,\dots,d_N$.
Two elements that lie in a common block of both divisions would have the same label, which is impossible.

It remains to find $E$.
Consider the network with a source $\sigma$, a sink $\sigma'$ and vertices $a_1,\dots,a_N,b_1,\dots,b_N$, with arcs $\sigma\to a_i$ of capacity $d_i$, arcs $a_i\to b_j$ of capacity $1$ for all $i,j$, and arcs $b_j\to\sigma'$ of capacity $d_j$.
An integral flow of value $r$ saturates all arcs at the source and at the sink, and the arcs $a_i\to b_j$ that carry flow $1$ give the pairs of a set $E$ as required.
Such a flow exists if every cut has capacity at least $r$.
Indeed, start from the zero flow and increase it by one unit along a path from $\sigma$ to $\sigma'$ in the residual network as long as there is such a path.
When there is none, the vertices that can be reached from $\sigma$ in the residual network form the source side of a cut whose capacity is the value of the flow.
So the process stops only at value $r$.

Consider a cut, and let $\mathcal A$ be the set of the vertices $a_i$ on the side of the source, with $s=\abs{\mathcal A}$.
The arcs from $\sigma$ to the vertices $a_i\notin\mathcal A$ contribute $\sum_{a_i\notin\mathcal A}d_i$ to the capacity.
A vertex $b_j$ contributes $d_j$ if it lies on the side of the source and $s$ if it lies on the side of the sink, so it contributes at least $\min(s,d_j)$.
Hence every cut has capacity at least $r$ if
\[
\sum_{a_i\in\mathcal A}d_i\le\sum_{j=1}^{N}\min(s,d_j)
\]
for every set $\mathcal A$ of $s$ indices.
For $s\le3$ the right side is $sN\ge6s$ and the left side is at most $5s$.
For $s=4$ the right side is at least $3N\ge18$, and the left side is at most $5+5+3+3=16$, since at most two $d_i$ are equal to $5$.
For $s\ge5$ the right side is $\sum_jd_j=r$, which is at least the left side.
\end{proof}

\paragraph{Witnesses for several top directions.}
We now construct the cleaving witnesses of \cref{app:PB3:def1}.
We use again the variables $x_0,y_1,\dots,y_{e-1}$, the two systems \eqref{eq:PB3:shared} and \eqref{eq:PB3:squares}, and the language of centers, leaves, star triples and pivot pairs of \cref{app:PB3:lem4}.
The blocks of a division are always of odd size at least three.

\begin{lemma}\label{app:PB3:lem11}
Let $g\ge2$.
A cleaving witness for $(e,c,g)$ exists over every algebraically closed field $F$ in each of the following cases:
\begin{enumerate}[label=(\roman*)]
\item $e\ge36g+20$ and $0\le c\le e-1$;
\item $g=2$, $e\ge6$ and $0\le c\le e-2$;
\item $g=2$, $e\ge20$ and $c=e-1$.
\end{enumerate}
\end{lemma}

The idea is the following.
For $c\le e-2$ we use all $e-1$ forms of the system \eqref{eq:PB3:shared}.
Besides the sum of the cubes, each further cubic form is given by a division of the variables $y_1,\dots,y_{e-1}$ and by one extra pair of these variables.
The form vanishes on the cubic consequences of the whole system, and its $e$ contractions are independent on the pivot pairs of its division and on its extra pair.
For $c=e-1$ we use the system \eqref{eq:PB3:squares}, and each form is given by a division of all $e$ variables, as in \cref{app:PB3:lem6}.
In both cases the forms that belong to different divisions do not interfere, because the divisions have no internal pair in common.

\begin{proof}
Write $r=e-1$, and let $Y$ be the set of the variables $y_1,\dots,y_r$.

Case $c\le e-2$, which covers (ii) and the corresponding part of (i).
Let $Q_1,\dots,Q_r$ be the forms \eqref{eq:PB3:shared} with $d=r$.
Take $Q_1,\dots,Q_c$ as the quadratic forms of the witness, put $q=Q_{c+1}$, and let $\lambda$ be the linear form with $\lambda(x_0)=1$, $\lambda(y_{c+1})=a$ and $\lambda(y_i)=0$ for $i\ne c+1$, where $a\in F$ is different from $0$ and $-1$.

Condition (a) of \cref{app:PB3:def1} holds, because by \cref{app:PB3:lem3}(i) all $re$ cubic consequences of $Q_1,\dots,Q_r$ are linearly independent.
For condition (b): for $i\le c$ the factor $y_i$ of $Q_i$ vanishes at $\lambda$, and $q(\lambda)=a(1+0)=a\ne0$.
For $i\le c$ the derivative $\partial Q_i/\partial y_i=x_0+\sum_{j\ne i}y_j$ has the value $1+a$ at $\lambda$, and $\partial Q_i/\partial y_j=y_i$ has the value $0$ for $j\ne i$.
So the Jacobian matrix with respect to $y_1,\dots,y_c$ is $1+a$ times the identity matrix, and (b) holds with $x_0$ in the role of $x_{i_0}$.

For condition (c) let $\Phi_1$ be the linear form on $S_3$ with the value $1$ on the cubes of the variables and $0$ on all other cubic monomials.
For $2\le s\le g$ we choose data $(\Pi_s,\epsilon_s)$, where $\Pi_s$ is a division of $Y$ into blocks with a choice of centers and of pairs of partners, and $\epsilon_s$ is a pair of distinct elements of $Y$, called the extra pair.
We require:
\begin{enumerate}[label=(\alph*)]
\item the extra pair $\epsilon_s$ is not a pivot pair of $\Pi_s$;
\item for $s\ne s'$, no pivot pair of $\Pi_s$ and not the extra pair $\epsilon_s$ is an internal pair of $\Pi_{s'}$ or is equal to $\epsilon_{s'}$.
\end{enumerate}
In case (i) take for $\Pi_2,\dots,\Pi_g$ the $g-1$ divisions of \cref{app:PB3:lem10}(iii), applied to $Y$ with $a=g-1$; this is possible since $r\ge36g+19$.
They have at most $2(g-1)r$ internal pairs together, and
\[
\binom r2-2(g-1)r=r\Bigl(\frac{r-1}2-2(g-1)\Bigr)\ge r\ge g-1 ,
\]
so we can choose $g-1$ distinct extra pairs none of which is an internal pair of any $\Pi_s$.
Since a pivot pair of $\Pi_s$ is an internal pair of $\Pi_s$, and two divisions have no internal pair in common, (a) and (b) hold.
In case (ii) we have $g=2$ and $r\ge5$.
Take for $\Pi_2$ one block if $r$ is odd, and two blocks of sizes $3$ and $r-3$ if $r$ is even, in which case $r\ge6$.
Take for $\epsilon_2$ any pair that is not one of the $r$ pivot pairs of $\Pi_2$; there is one, since $\binom r2>r$.
Condition (b) is empty.

For $2\le s\le g$ define a linear form $\Phi_s$ on $S_3$ as follows.
Write $\{i,j\}$ for the pair $\{y_i,y_j\}$, put $A_{ij}=1$ if $\{i,j\}=\epsilon_s$ and $A_{ij}=0$ otherwise, and for distinct $i,j,l$ put $T_{ijl}=1$ if $\{y_i,y_j,y_l\}$ is a star triple of $\Pi_s$ and $T_{ijl}=0$ otherwise.
Then let
\begin{align*}
\Phi_s(y_i^2y_j)&=A_{ij},\qquad \Phi_s(y_iy_jy_l)=T_{ijl},\\
\Phi_s(x_0y_iy_j)&=X_{ij},\qquad\text{where }X_{ij}=-A_{ij}-\sum_{l\ne i,j}T_{ijl},\\
\Phi_s(x_0y_i^2)&=-\sum_{j\ne i}A_{ij},\qquad
\Phi_s(x_0^2y_i)=-\sum_{j\ne i}X_{ij},
\end{align*}
for distinct indices $i,j,l$, and let $\Phi_s$ vanish on the cubes $x_0^3$ and $y_i^3$.
This gives a value to every cubic monomial.

We check that $\Phi_s$ vanishes on the cubic consequences of all the forms $Q_1,\dots,Q_r$.
By the expansions in the proof of \cref{app:PB3:lem3}(i), with $d=r$,
\begin{align*}
\Phi_s(y_jQ_i)&=X_{ij}+A_{ij}+\sum_{l\ne i,j}T_{ijl}=0\qquad(j\ne i),\\
\Phi_s(y_iQ_i)&=-\sum_{j\ne i}A_{ij}+\sum_{j\ne i}A_{ij}=0,\\
\Phi_s(x_0Q_i)&=-\sum_{j\ne i}X_{ij}+\sum_{j\ne i}X_{ij}=0 .
\end{align*}
The form $\Phi_1$ vanishes on the consequences as well, since the forms $Q_i$ contain no square, by \cref{app:PB3:lem5}(iv).

It remains to show that the $ge$ linear forms $Q\mapsto\Phi_s(vQ)$, one for each $s$ and each variable $v$, are linearly independent.
We exhibit $ge$ quadratic monomials on which the matrix of their values has determinant $1$ or $-1$.
For $s=1$ take the $e$ squares of the variables.
For $s\ge2$ take the products $y_iy_j$ for the $r$ pivot pairs $\{i,j\}$ of $\Pi_s$ and for the extra pair $\epsilon_s$, which are $e$ monomials.
By (a), (b) and \cref{app:PB3:lem4} these $ge$ monomials are distinct.

Let $\{i,j\}$ be a pair of elements of $Y$.
The values of the forms of $\Phi_s$ at the monomial $y_iy_j$ are
\begin{equation}\label{eq:PB3:rows}
\Phi_s(x_0y_iy_j)=X_{ij},\qquad \Phi_s(y_i^2y_j)=\Phi_s(y_iy_j^2)=A_{ij},\qquad \Phi_s(y_ly_iy_j)=T_{ijl}\quad(l\ne i,j).
\end{equation}
If $\{i,j\}$ is neither an internal pair of $\Pi_s$ nor equal to $\epsilon_s$, then $A_{ij}=0$ and all $T_{ijl}=0$, since a star triple consists of elements of one block.
So all values \eqref{eq:PB3:rows} are zero in this case.
By (b), this applies to the monomials chosen for $s'\ne s$.
The forms of $\Phi_1$ vanish at every monomial $y_iy_j$, and at the square $v'^2$ the form of $\Phi_1$ for the variable $v$ has the value $1$ if $v=v'$ and $0$ otherwise.
Order the rows by $s$ and the columns by the index $s$ of the monomials.
The matrix is then block lower triangular, the diagonal block of $s=1$ is the identity matrix, and its determinant is the product of the diagonal blocks $M_s$ for $s\ge2$.

Fix $s\ge2$.
Add to the row of $x_0$ in $M_s$ the rows of all the variables $y_l$.
This does not change the determinant.
By \eqref{eq:PB3:rows} the new entry in the column of $y_iy_j$ is
\[
X_{ij}+2A_{ij}+\sum_{l\ne i,j}T_{ijl}=A_{ij}.
\]
It is $0$ in the columns of the pivot pairs, by (a), and $1$ in the column of $\epsilon_s$.
In the column of the pivot pair $\varpi(y_z)$ of an element $y_z$ of $Y$, the row of $y_l$ has the entry $A_{\varpi(y_z)}=0$ if $y_l\in\varpi(y_z)$, and otherwise the entry $1$ or $0$ according as $\{y_l\}\cup\varpi(y_z)$ is a star triple or not, that is, according as $l=z$ or not, by \cref{app:PB3:lem4}.
So the rows of $y_1,\dots,y_r$ restricted to the pivot columns form the identity matrix, and the new row of $x_0$ is zero there and $1$ in the column of the extra pair.
The determinant of $M_s$ is $1$.

Case $c=e-1$, which covers (iii) and the remaining part of (i).
Let $Q_1,\dots,Q_r$ and $q$ be the forms \eqref{eq:PB3:squares}, and let $\lambda$ be the linear form with $\lambda(x_0)=1$ and $\lambda(y_i)=0$.
Conditions (a) and (b) of \cref{app:PB3:def1} hold by parts (i) to (iii) of \cref{app:PB3:lem6}, whose proofs do not use the assumption $e\ge5$.
Let $Z$ be the set of all $e$ variables.
In case (i) let $\Pi_1,\dots,\Pi_g$ be the $g$ divisions of \cref{app:PB3:lem10}(iii) with $a=g$, which exist since $e\ge36g+20$; in case (iii) let $\Pi_1,\Pi_2$ be the two divisions of \cref{app:PB3:lem10}(iv).
In every division choose $x_0$ as the center of its block, choose centers of the other blocks, and divide the leaves into pairs.
Let $\Phi_s$ be the unique linear form on $S_3$ that vanishes on the cubic consequences of \eqref{eq:PB3:squares} and whose value on a product of three distinct variables is $1$ if they form a star triple of $\Pi_s$ and $0$ otherwise; it exists by \cref{app:PB3:lem3}(ii).

For each $s$ take the $e$ quadratic monomials $m_z$, $z\in Z$, given by the pivot pairs of $\Pi_s$.
These $ge$ monomials are distinct, since pivot pairs are internal pairs and the divisions have no internal pair in common.
The matrix of the values $\Phi_s(z'm_z)$, with $z'$ and $z$ in $Z$ and $m_z$ formed with $\Pi_s$, has determinant $1$.
This is the computation in the proof of \cref{app:PB3:lem6}(iv), which uses only that the blocks have odd size at least three and that $x_0$ is the center of its block.
Now let $s'\ne s$, and let $m_z=vv'$ be a monomial chosen for $\Pi_s$.
Its two variables $v,v'$ are not an internal pair of $\Pi_{s'}$.
For a variable $z'$ different from $v$ and $v'$, the value $\Phi_{s'}(z'vv')$ is zero, because a star triple of $\Pi_{s'}$ lies in one block.
The value $\Phi_{s'}(v^2v')$ is zero or equal to $-\Phi_{s'}(x_0vv')$ by \cref{app:PB3:lem3}(ii), and $\{x_0,v,v'\}$ is not a star triple of $\Pi_{s'}$ for the same reason; the same holds for $\Phi_{s'}(vv'^2)$.
So the matrix of all $ge$ forms on the $ge$ chosen monomials is block diagonal, with diagonal blocks of determinant $1$.
\end{proof}

\paragraph{Monotonicity and propagation.}
With these witnesses, the arguments of \cref{app:PB3:cleaving-data} give the statements for several top directions.
We call a law of type $(1,e,h,g)$ over a field $F$ an independent-consequence law if its quadratic product is onto and it has independent consequences, and we use the variety $\mathfrak B_{e,c,g}(F)$ of such laws defined before \cref{app:PB3:lem7}.

\begin{theorem}\label{app:PB3:thm2}
Let $g\ge2$, and let $(e,c)$ satisfy one of the following conditions: $e\ge36g+20$ and $0\le c\le e-1$; or $g=2$, $e\ge6$ and $0\le c\le e-2$; or $g=2$, $e\ge20$ and $c=e-1$.
Put $h=D_e-c$.
\begin{enumerate}[label=(\roman*)]
\item If every structural law of type $(1,e,h-1,g)$ with onto quadratic product and independent consequences has optimal multiplication rate over every nonzero commutative ring, then so has every structural law of type $(1,e,h,g)$ with onto quadratic product and independent consequences.
\item Let $F$ be an algebraically closed field.
If every local algebra over $F$ with radical Hilbert function $(1,e,h-1,g)$ whose quadratic relations have independent cubic consequences is smoothable, then every independent-consequence law of type $(1,e,h,g)$ over $F$ is smoothable.
\end{enumerate}
\end{theorem}

The theorem imposes no condition on the rank of the pairing of the given law, and its top corrections are arbitrary.
In (ii) the hypothesis is about local algebras.
Over $F$ it says nothing about laws whose quadratic relations have dependent consequences, and the conclusion says nothing about them either.

\begin{proof}
(i) The proof of \cref{app:PB3:thm1}(iii) applies without change.
It uses \cref{app:PB3:lem7}, \cref{app:PB3:prop4}, which hold for every $g$, and the existence of cleaving witnesses for $(e,c,g)$ in every characteristic, which is \cref{app:PB3:lem11}.

(ii) Let $C$ be an independent-consequence law of type $(1,e,h,g)$ over $F$, and let $\chi$ be a chart with $C$ in $\mathfrak B_\chi$.
By \cref{app:PB3:prop4}, applied with the witnesses of \cref{app:PB3:lem11}, the images of the $F$-points of the rings $P_j$ are dense in $\mathfrak B_\chi$.
At such an image the chart law carries cleaving data, and its quotient by $Fw$ has onto quadratic product, independent consequences and a pairing onto $\Hom(V,L)$.
So the top layer of the quotient is spanned by products of three elements of the first layer, the square of its radical is the sum of its quadratic and top layers, and the quotient is a local algebra with radical Hilbert function $(1,e,h-1,g)$ whose quadratic relations have independent consequences.
It is smoothable by hypothesis, and the chart law at the image is smoothable by \cref{app:PB3:lem2}(ii).
The points of $\mathfrak B_\chi$ whose chart law is smoothable form a closed set, which therefore is all of $\mathfrak B_\chi$.
\end{proof}

The next corollary carries nonsmoothability from $c$ to $c+1$ relations, as \cref{app:PB3:cor2} does for one top direction.

\begin{corollary}\label{app:PB3:cor3}
Let $g\ge2$ and let $(e,c)$ be as in \cref{app:PB3:thm2}.
Put $h=D_e-c$ and $n'=e+h+g$, and let $F$ be an algebraically closed field.
Suppose that some independent-consequence law of type $(1,e,h,g)$ over $F$ is not smoothable.
Then the points of $\mathfrak B_{e,c+1,g}(F)$ whose law has a bilinear multiplication tensor of border rank greater than $n'$ form a dense open subset.
These laws are not smoothable, and their multiplication tensors of every order have border rank greater than $n'$.
\end{corollary}

\begin{proof}
Write $\mathfrak B=\mathfrak B_{e,c+1,g}(F)$; the length of its laws is $n'$.
By \cref{app:PB3:thm2}(ii) there is a local algebra $B_0$ over $F$ with radical Hilbert function $(1,e,h-1,g)$, whose quadratic relations have independent consequences, that is not smoothable.
It is the law of a point of $\mathfrak B$, so $\mathfrak B$ is not empty, and it is irreducible.
The structure constants of the law of a point of $\mathfrak B_\chi$ are regular functions on $\mathfrak B_\chi$, for every chart $\chi$.
So the points with a smoothable law form a closed subset of $\mathfrak B$, and its complement $\mathfrak B'$ is open and contains the point of $B_0$.

As in the proof of \cref{app:PB3:cor2} we need a frame.
The radical of $B_0$ is generated by the classes of the variables, so there is a set $\mathcal B$, consisting of $1$, the variables, $h-1$ quadratic monomials and $g$ cubic monomials, for which the variables are a frame of $B_0$.
The points of $\mathfrak B$ at which the variables are a frame for $\mathcal B$ form an open subset, since on each chart this is the nonvanishing of a determinant of regular functions.
It meets $\mathfrak B'$, at the point of $B_0$.
By \cref{app:PB3:cor1} the law at a point of the intersection has a bilinear multiplication tensor of border rank greater than $n'$.
The points of $\mathfrak B$ at which this border rank is at most $n'$ form a closed subset, and we have just seen that it is not all of $\mathfrak B$.
Its complement is open and dense.
The last sentence follows as in the proof of \cref{app:PB3:prop1}.
\end{proof}

\paragraph{The count with several top directions.}
We turn to the comparison of dimensions.
It is the count of \cref{app:PB3:prop2} for the independent-consequence laws with $g$ top directions.
For $g=1$ it reduces to the count of \cref{app:PB3:prop2} with $k=e$; this can be checked with \cref{app:PB3:lem9}(i).
Put $M=C_e-ce$, the dimension of the space of cubic forms modulo the cubic consequences of $c$ quadratic relations with independent consequences, and
\begin{equation}\label{eq:PB3:Dcount}
\mathcal D(e,c,g)=e+c\,(D_e-c)+g\,(M-g)+cg-e\,(1+e+D_e-c+g).
\end{equation}
Expanding, one finds
\[
\mathcal D(e,c,g)=gC_e-g^2-e\,(e+D_e+g)+c\,\bigl(D_e-c-(g-1)e+g\bigr).
\]
On the right of \eqref{eq:PB3:Dcount}, $c(D_e-c)$ counts the quadratic relations, $g(M-g)$ the cubic relations, $cg$ the top corrections of the quadratic relations, and $e$ the translations.

\begin{proposition}\label{app:PB3:prop5}
Let $e\ge1$, $g\ge1$ and $0\le c\le e$, put $h=D_e-c$, $M=C_e-ce$ and $n=1+e+h+g$, and suppose that $g\le M$.
If $\mathcal D(e,c,g)\ge0$, then for every algebraically closed field $F$ the points of $\mathfrak B_{e,c,g}(F)$ whose law has a bilinear multiplication tensor of border rank greater than $n$ form a dense open subset.
These laws are not smoothable, and their multiplication tensors of every order have border rank greater than $n$.
\end{proposition}

\begin{proof}
We construct a family of local algebras with monomial basis, as in the proof of \cref{app:PB3:prop2}, and apply \cref{app:PB3:prop1}.

Step 1 (a chart).
By \cref{app:PB3:lem3} there are $c$ quadratic forms with integer coefficients whose $ce$ cubic consequences are linearly independent over every field: for $c\le e-1$ the forms \eqref{eq:PB3:shared} with $d=c$, and for $c=e$ the forms \eqref{eq:PB3:squares}.
Each of these forms contains one monomial, namely $x_0y_i$ or the square of a variable, that occurs in no other form of the system.
Let $R$ be the set of these $c$ monomials, and let $R_3$ be a set of $ce$ cubic monomials on which the cubic consequences have a nonzero minor.
Since $g\le M$ we can choose a set $G=\{f_1,\dots,f_g\}$ of $g$ cubic monomials outside $R_3$.

Step 2 (the parameters).
The parameters are numbers $\rho_{r,m}$ for $r\in R$ and the quadratic monomials $m\notin R$, numbers $\sigma_{f,s}$ for $1\le s\le g$ and the cubic monomials $f$ outside $R_3\cup G$, and numbers $\lambda_{r,s}$ for $r\in R$ and $1\le s\le g$.
Their number is $c(D_e-c)+g(M-g)+cg$.
Put $Q_r=r-\sum_{m\notin R}\rho_{r,m}m$ and let $K$ be the span of these forms.
Let $\mathcal P$ be the open subset of the affine space of parameters where the minor on the rows $R_3$ of the cubic consequences $x_iQ_r$ is not zero.
It is not empty, because it contains the point at which the $Q_r$ are the forms of Step 1, and it is irreducible.
At a point of $\mathcal P$ let $\Phi_1,\dots,\Phi_g$ be the linear forms on $S_3$ with
\[
\Phi_s(f_t)=\delta_{st},\qquad\Phi_s(f)=\sigma_{f,s}\quad(f\notin R_3\cup G),
\]
whose values on the monomials of $R_3$ are determined by the conditions $\Phi_s(x_iQ_r)=0$.
These values are regular functions on $\mathcal P$, by Cramer's rule.

Step 3 (the ideals).
For $P\in\mathcal P$ put
\[
I_P=\operatorname{span}\Bigl\{Q_r-\sum_s\lambda_{r,s}f_s:r\in R\Bigr\}+\bigcap_s\ker\Phi_s+(x_1,\dots,x_e)^4 ,
\]
where the kernels are taken in $S_3$.
This is an ideal: for a variable $x$, the product of $x$ with a generator of the first kind is $xQ_r$, which lies in the kernels, plus a form of degree four.
Let $\mathcal B$ consist of $1$, the variables, the $h$ quadratic monomials outside $R$, and $f_1,\dots,f_g$; it has $n$ elements.
Modulo $I_P$ every $r\in R$ is congruent to $\sum_m\rho_{r,m}m+\sum_s\lambda_{r,s}f_s$, every cubic form $f$ to $\sum_s\Phi_s(f)f_s$, and every form of degree four to zero.
So $\mathcal B$ spans $S/I_P$.
Let a combination of elements of $\mathcal B$ lie in $I_P$.
An element of $I_P$ has no terms of degree at most one, so the combination has none either.
Write it as $\sum_r\alpha_r(Q_r-\sum_s\lambda_{r,s}f_s)$ plus an element of $\bigcap_s\ker\Phi_s$ plus a form of degree four.
Its part of degree two is $\sum_r\alpha_rQ_r$, and it contains no monomial of $R$, so all $\alpha_r$ vanish; then its part of degree three lies in the kernels, and applying $\Phi_t$ shows that the coefficient of $f_t$ is zero.
So $\mathcal B$ is a basis of $S/I_P$, which is condition (a) of a family with monomial basis.

The products of the variables with the elements of $\mathcal B$ are as follows: a product $x_ix_j$ outside $R$ is in $\mathcal B$; a product $x_ix_j=r\in R$ is congruent to $\sum_m\rho_{r,m}m+\sum_s\lambda_{r,s}f_s$; the product of $x_i$ with a quadratic monomial $m\notin R$ is congruent to $\sum_s\Phi_s(x_im)f_s$; and $x_if_s$ is congruent to zero.
These coordinates are regular functions on $\mathcal P$, which is condition (b).
For condition (c), let $L_0$ be the field generated by them.
It contains the $\rho_{r,m}$, the $\lambda_{r,s}$ and the values $\Phi_s(x_im)$ for $m\notin R$.
For $r\in R$ we have $\Phi_s(x_ir)=\sum_{m\notin R}\rho_{r,m}\Phi_s(x_im)$, since $\Phi_s(x_iQ_r)=0$.
Every cubic monomial is a product $x_im$ of a variable and a quadratic monomial, so $L_0$ contains all values of the $\Phi_s$, in particular the $\sigma_{f,s}$.
Thus $L_0$ is the function field of $\mathcal P$.

Step 4 (the members).
For $P\in\mathcal P$ the algebra $S/I_P$ is local, with radical generated by the variables.
The square of the radical is spanned by the quadratic monomials outside $R$ and by the $f_s$, its cube by the $f_s$, and its fourth power is zero.
So $S/I_P$ has radical Hilbert function $(1,e,h,g)$.
Its quadratic relations are $K$, since $Q_r$ is congruent to an element of the cube of the radical, and they have independent consequences.
With the span of the variables as first layer, the span of the quadratic monomials outside $R$ as quadratic layer and the span of the $f_s$ as top layer, $S/I_P$ is an independent-consequence law of type $(1,e,h,g)$, and so it is isomorphic to the law of a point of $\mathfrak B_{e,c,g}(F)$.

Step 5 (conclusion).
We have $\dim\mathcal P+e-en=\mathcal D(e,c,g)\ge0$.
By \cref{app:PB3:prop1} there is a point $P$ for which the bilinear multiplication tensor of $S/I_P$ has border rank greater than $n$.
The points of $\mathfrak B_{e,c,g}(F)$ at which this border rank is at most $n$ form a closed subset, since on each chart $\mathfrak B_\chi$ the structure constants are regular functions.
By Step 4 this subset is not all of $\mathfrak B_{e,c,g}(F)$.
Since $\mathfrak B_{e,c,g}(F)$ is irreducible, its complement is open and dense.
The last sentence follows as in the proof of \cref{app:PB3:prop1}.
\end{proof}

For two top directions the count is
\begin{equation}\label{eq:PB3:Dtwo}
\mathcal D(e,c,2)=-c^2+\frac{c\,(e^2-e+4)}{2}-\frac{e^3}{6}-\frac{e^2}{2}-\frac{4e}{3}-4 ,
\end{equation}
which follows from the expanded formula with $D_e-e+2=(e^2-e+4)/2$ and $2C_e-4-e(e+D_e+2)=-e^3/6-e^2/2-4e/3-4$.

\begin{corollary}\label{app:PB3:cor4}
Let $e\ge20$, and put
\[
c_0(e)=\begin{cases}\lfloor e/3\rfloor+2,&\text{if }e\equiv0\pmod3,\text{ or }e\equiv1\pmod3\text{ and }e\ge49,\\[2pt] \lfloor e/3\rfloor+3,&\text{otherwise}.\end{cases}
\]
Let $c_0(e)\le c\le e$, put $h=D_e-c$ and $n=e+h+3$, and let $F$ be an algebraically closed field of any characteristic.
The points of $\mathfrak B_{e,c,2}(F)$ whose law has a bilinear multiplication tensor of border rank greater than $n$ form a dense open subset.
The generic independent-consequence law of type $(1,e,h,2)$ over $F$ is therefore a local algebra with radical Hilbert function $(1,e,h,2)$ that is not smoothable, and its multiplication tensors of every order have border rank greater than its length $n$.
\end{corollary}

As in the case of one top direction, the corollary is about border rank at exponent one.
It gives no lower bound for the asymptotic rank.

\begin{proof}
By \eqref{eq:PB3:Dtwo},
\[
\mathcal D(e,c+1,2)-\mathcal D(e,c,2)=\frac{e^2-e+4}{2}-2c-1\ge\frac{(e-2)(e-3)}{2}>0\qquad(c\le e-1),
\]
so $\mathcal D(e,c,2)$ increases with $c$ on $0\le c\le e$.
It suffices to show $\mathcal D(e,c_0(e),2)>0$.
Write $e=3t+\epsilon$ with $\epsilon\in\{0,1,2\}$.
Substituting $c=t+3$ and $c=t+2$ in \eqref{eq:PB3:Dtwo} gives
\begin{center}
\begin{tabular}{@{}lll@{}}
\toprule
$e\bmod 3$ & $\mathcal D(e,\lfloor e/3\rfloor+3,2)$ & $\mathcal D(e,\lfloor e/3\rfloor+2,2)$\\
\midrule
$0$ & $(13e^2-75e-126)/18$ & $(2e^2-27e-36)/9$\\
$1$ & $(5e^2-34e-52)/9$ & $(e^2-47e-62)/18$\\
$2$ & $(7e^2-61e-86)/18$ & \\
\bottomrule
\end{tabular}
\end{center}
The three entries of the middle column are positive for $e\ge10$.
The entry $(2e^2-27e-36)/9$ is positive for $e\ge15$, and $(e^2-47e-62)/18$ is positive for $e\ge49$.
So $\mathcal D(e,c_0(e),2)>0$ for all $e\ge20$, and hence $\mathcal D(e,c,2)>0$ for $c_0(e)\le c\le e$.
Also $M=C_e-ce\ge C_e-e^2=e(e-1)(e-2)/6\ge2$.
\Cref{app:PB3:prop5} gives the first assertion.
The laws of $\mathfrak B_{e,c,2}(F)$ whose cubic map $\Phi$ is onto $F^2$ form a nonempty open subset, and these laws are local algebras with radical Hilbert function $(1,e,h,2)$; so the generic law is such an algebra, and it lies in the dense open subset of the first assertion.
\end{proof}

\begin{remark}\label{app:PB3:rem4}
The count of \cref{app:PB3:prop5} is used here only at a single value of $c$ for each $e$ and then for each larger $c$ separately.
For $c\le e-1$ the interval can also be obtained from its first value by \cref{app:PB3:cor3} with $g=2$, which applies for $e\ge20$ and every $c\le e-1$.
The count needs quadratic relations with independent consequences.
Products of disjoint pairs of variables, $x_{2a-1}x_{2a}$, give such relations only for $2c\le e$.
The systems of \cref{app:PB3:lem3} give them for every $c\le e$, and this is why the count applies on the whole interval of the corollary.
\end{remark}

\subsubsection{Pairings with nonunit factors and further ranges}\label{app:PB3:nonunit}

The theorems on normalized laws assume that the pairing has the form $x_iu_j=\delta_{ij}\ell$ on the active basis vectors.
For the structural law attached to an algebra over a valuation ring, as in the proof of \cref{src:14.10:thm1}, Smith reduction gives only $x_iu_j=\delta_{ij}c_i\ell$, with nonzero factors $c_i$ that need not be units.
We show that every statement on the rate of normalized laws extends to such pairings, and as a consequence to finite free algebras over arbitrary rings whose geometric prime fibers are local with a top layer of dimension one.
We also state the ranges of the type $(1,e,h,1)$ and of the active rank $k$ in which normalized laws have optimal rate, besides the band of \cref{src:15.2}.
They concern either a small active rank or the two largest second layers, and their proofs occupy the rest of this part of the appendix.

To speak about all these ranges at once we give a name to the property in question.
For integers $e$, $h$, $k$ with $1\le k\le\min(e,h)$ and $h\le D_e$ we say that $(e,h,k)$ has property (N) if every normalized law of type $(1,e,h,1)$ with active rank $k$, over every nonzero commutative ring, has optimal multiplication rate.
Since every such law is a base change of the universal normalized law over $U_{e,h,k}$, property (N) holds as soon as this universal law has rate at most $e+h+2$ over $U_{e,h,k}$.

\begin{theorem}\label{app:PB3:thm3}
Let $1\le k\le\min(e,h)$ and $h\le D_e$, and put $h_0=\binom e2$.
The triple $(e,h,k)$ has property (N) in each of the following cases:
\begin{enumerate}[label=(\arabic*)]
\item $1\le k\le5$ and $h\ge h_0+1$; or $k=6$, $h\ge h_0+1$ and $D_e-h\le14$;
\item $2\le k\le5$, $e>k$ and $h\ge h_0$; or $k=6$, $e>6$, $h\ge h_0$ and $D_e-h\le14$;
\item $e=k\le4$ and $k\le h\le D_e$; or $e=k=5$ and $h=5$ or $7\le h\le15$; or $(e,h,k)=(6,7,6)$;
\item $h=D_e$ or $h=D_e-1$, with any $k$.
\end{enumerate}
In each of these cases every normalized law of type $(1,e,h,1)$ with active rank $k$ over an algebraically closed field is smoothable.
\end{theorem}

Since $D_e-h_0=e$, the conditions $h\ge h_0+1$ and $h\ge h_0$ say that there are at most $e-1$, respectively at most $e$, quadratic relations.
For a small active rank, (1) and (2) thus reach well beyond the band $c\le\lfloor2e/3\rfloor$ of \cref{src:15.2}.
Case (3) contains the normalized laws of type $(1,5,5,1)$ with active rank $5$, of length twelve, and those of type $(1,6,7,1)$ with active rank $6$, of length fifteen.
The triple $(e,h,k)=(5,6,5)$ is not covered.
Case (4) allows an unbounded active rank; for $e\ge2$ it is also contained in the band of \cref{src:15.2}(i), since $c\le1\le\lfloor2e/3\rfloor$, and the proof given here is independent of that band.
Case (4) is proved in \cref{sec:app:PB3:largest}, and cases (1) to (3) in \cref{sec:app:PB3:moment}.

The next proposition is the extension to pairings with nonunit factors.
Its proof parametrizes such laws by a polynomial ring over $\Z$ in which the factors are independent variables.
After these variables are inverted, which is a pure extension, the law becomes normalized.

\begin{proposition}\label{app:PB3:prop6}
Let $O$ be a domain, and let $C=O1\oplus V\oplus W\oplus O\ell$ be a structural law of type $(1,e,h,1)$ over $O$.
Suppose that $V$ and $W$ have bases $x_1,\dots,x_e$ and $u_1,\dots,u_h$ and that there are nonzero elements $c_1,\dots,c_k$ of $O$, with $1\le k\le\min(e,h)$ and $c_i$ dividing $c_{i+1}$ for $i<k$, such that
\[
x_iu_j=\delta_{ij}\,c_i\,\ell\quad(i,j\le k),\qquad x_iu_j=0\quad\text{if }i>k\text{ or }j>k .
\]
If $(e,h,k)$ has property (N), then $C$ has optimal multiplication rate over $O$.
\end{proposition}

\begin{proof}
Step 1 (the constraints).
Write $x_ax_b=\sum_j\beta^j_{ab}u_j+\tau_{ab}\ell$.
For $a,b,c\le e$ the product $(x_ax_b)x_c$ is $c_c\beta^c_{ab}\ell$ if $c\le k$ and zero if $c>k$.
By associativity and commutativity it is symmetric in $a,b,c$.
If $c\le k$ and $a>k$, then $c_c\beta^c_{ab}\ell=(x_cx_b)x_a=0$, and since $c_c$ is a nonzero element of the domain $O$, we get $\beta^c_{ab}=0$.
So the active components of the products that involve an inactive generator vanish.
Let $I$ be a multiset of three active indices and let $a$ be its largest element.
For $b\in I$ write $I\setminus b$ for the multiset obtained by removing one copy of $b$.
Symmetry gives $c_b\beta^b_{I\setminus b}=c_a\beta^a_{I\setminus a}$, where $\beta^b_{I\setminus b}$ denotes the component along $u_b$ of the product of the two generators indexed by $I\setminus b$.
Since $c_b$ divides $c_a$ and $c_b\ne0$, this means
\begin{equation}\label{eq:PB3:ratio}
\beta^b_{I\setminus b}=\frac{c_a}{c_b}\,s_I,\qquad s_I=\beta^a_{I\setminus a},
\end{equation}
where $c_a/c_b$ is the element $c_{b+1}/c_b\cdots c_a/c_{a-1}$ of $O$.

Step 2 (a universal law).
Let $U'$ be the polynomial ring over $\Z$ in the following variables: $c_1$; $q_1,\dots,q_{k-1}$; a variable $s_I$ for each multiset $I$ of three active indices; variables $\beta^j_{ab}=\beta^j_{ba}$ for $j>k$ and $a,b\le e$; and variables $\tau_{ab}=\tau_{ba}$ for $a,b\le e$.
Put $c_i=c_1q_1\cdots q_{i-1}$.
Over $U'$ define a law on the free module with basis $1$, $x_1,\dots,x_e$, $u_1,\dots,u_h$, $\ell$ by the displayed pairing, by the products $x_ax_b=\sum_j\beta^j_{ab}u_j+\tau_{ab}\ell$, and by setting the remaining products of radical elements to zero.
Here the inactive components $\beta^j_{ab}$, $j>k$, and the $\tau_{ab}$ are the variables, and the active components of products that involve an inactive generator are zero.
For active indices $a_1,a_2,b$ the component of $x_{a_1}x_{a_2}$ along $u_b$ is defined by \eqref{eq:PB3:ratio}: it is $(c_m/c_b)\,s_I$, where $I=\{a_1,a_2,b\}$, $m$ is the largest element of $I$, and $c_m/c_b$ stands for the product $q_b\cdots q_{m-1}$.
Each active component is defined exactly once, because the pair of generators and the index $b$ determine $I$.
The product $(x_ax_b)x_c$ is then $c_{\max I}\,s_I\,\ell$ if $a,b,c\le k$, with $I=\{a,b,c\}$, and zero otherwise.
This is symmetric in $a,b,c$, so the cubic array is symmetric and the law is a structural law of type $(1,e,h,1)$, by \cref{sec:src:15.1}.
By Step 1, the law $C$ is the base change of this universal law along the homomorphism $U'\to O$ that sends $c_1$ to $c_1$, $q_i$ to $c_{i+1}/c_i$, $s_I$ to the component $\beta^a_{I\setminus a}$ of $C$, and the other variables to the corresponding coefficients of $C$.

Step 3 (purity).
Let $\pi=c_1q_1\cdots q_{k-1}$ and $P'=U'[1/\pi]$.
For every prime number $p$ the ring $U'/pU'$ is a polynomial ring over $\F_p$ and $\pi$ is not zero in it, so $U'/pU'\to P'/pP'$ is injective.
The ring $P'$ is torsion-free, and \cref{src:14.8:lem1} shows that $U'\subset P'$ is pure as an inclusion of abelian groups.

Step 4 (normalization).
Over $P'$ the elements $c_i$ are units.
Put $u'_i=u_i/c_i$ for $i\le k$ and $u'_j=u_j$ for $j>k$.
Then $x_iu'_j=\delta_{ij}\ell$ for $i,j\le k$, and the component of $x_ax_b$ along $u'_c$, for $a,b,c\le k$, is $c_c\beta^c_{ab}=c_{\max I}s_I$ with $I=\{a,b,c\}$, which is symmetric in the three indices.
So in the bases $(x_i)$ and $(u'_j)$ the law over $P'$ is a normalized law of type $(1,e,h,1)$ with active rank $k$.
By property (N) it has rate at most $e+h+2$ over $P'$.
By \cref{src:2.5} the universal law has rate at most $e+h+2$ over $U'$, and by base change so has $C$ over $O$.
The lower bound is \eqref{eq:src:4.1}.
\end{proof}

No element of $O$ is inverted in this proof.
The divisibility $c_i\mid c_{i+1}$ is used only to write the active components with polynomial parameters; over a valuation ring it can always be achieved by ordering the factors, since of two elements of a valuation ring one divides the other.

We apply the proposition to algebras whose geometric prime fibers are local.
For a local algebra over an algebraically closed field with radical Hilbert function $(1,e,h,1)$, the pairing rank was defined before \cref{app:PB3:prop2}.

\begin{theorem}\label{app:PB3:thm4}
Let $C$ be a finite free commutative associative unital algebra of rank $r$ over a nonzero commutative ring $A$.
Suppose that for every prime $\mathfrak p$ of $A$ the geometric fiber of $C$ at $\mathfrak p$ is local and that it either belongs to one of the classes (i) and (ii) of \cref{src:14.10:thm1}, or has radical Hilbert function $(1,e,h,1)$ and pairing rank $k$ for a triple $(e,h,k)$ with property (N).
The class, the type and the pairing rank may vary with $\mathfrak p$.
Then every multiplication tensor of $C$ of fixed order has asymptotic rank $r$ over $A$.
\end{theorem}

In particular this applies to the triples of \cref{app:PB3:thm3} and, for each $k$, to the triples $(e,D_e-c,k)$ with $c$ in the band of \cref{src:15.2}(i).
The hypothesis is on the geometric fibers, but the proof applies \cref{app:PB3:prop6} to structural laws over valuation rings, which are normalized only up to the factors $c_i$.
For a structural law over a general ring the analogous shortcut is not available: a hypothesis on its geometric fibers does not make it normalized, and the theorems on structural laws need their own hypotheses, a normalized pairing or an onto quadratic product with independent consequences.

\begin{proof}
Step 1 of the proof of \cref{src:14.10:thm1} reduces the assertion to the following situation, with the same justification.
After the faithfully flat extension $A\to C$ and passage to the valuation ring $O$ of a bounded seminorm of the coefficient ring, we have a finite free augmented algebra $D=O1\oplus J$ over a valuation domain $O$ with fraction field $K$.
Over an algebraic closure of $K$ the algebra $D$ is a geometric fiber of $C$ at some prime of $A$, extended to a larger algebraically closed field, and $J$ becomes its radical.
It suffices to show that $D$ has rate at most $r$ over $O$ for each such $O$.

If the generic geometric fiber of $D$ belongs to class (i) or (ii) of \cref{src:14.10:thm1}, this is shown in the proof of that theorem, whose Steps 2 to 8 use only the type of the generic fiber.
Suppose now that the generic geometric fiber has radical Hilbert function $(1,e,h,1)$ and pairing rank $k$, with $(e,h,k)$ having property (N).
Then $J_K^4=0$, $\dim J_K^3=1$, $\dim J_K^2=h+1$ and $\dim J_K/J_K^2=e$.
Step 2 of the proof of \cref{src:14.10:thm1} applies without change.
It gives saturated free direct summands $J\cap J_K^3=O\ell\subset J\cap J_K^2=W\oplus O\ell$ of $J$, with $W$ of rank $h$, and a free complement $V$ of rank $e$, such that
\[
D=O1\oplus V\oplus W\oplus O\ell,\qquad VV\subseteq W\oplus O\ell,\quad VW\subseteq O\ell,\quad W^2=0,\quad J\ell=0 .
\]
So $D$ is a structural law of type $(1,e,h,1)$ over $O$.
Let $C_0\colon V\times W\to O$ be its pairing, defined by $xw=C_0(x,w)\ell$.
Over the algebraic closure of $K$ the modules $V$, $W$ and $O\ell$ become complements of the layers of the radical filtration, so $C_0$ has rank $k$ over $K$.
Smith reduction of the matrix of $C_0$ over the valuation ring $O$ gives bases $x_1,\dots,x_e$ of $V$ and $u_1,\dots,u_h$ of $W$ with $C_0(x_i,u_j)=\delta_{ij}c_i$ for $i,j\le k$, with nonzero $c_i$ and $c_i\mid c_{i+1}$, and $C_0(x_i,u_j)=0$ otherwise.
\Cref{app:PB3:prop6} shows that $D$ has rate at most $e+h+2=r$ over $O$.

As in Step 8 of the proof of \cref{src:14.10:thm1}, the maximum over the valuation rings and the faithfully flat descent of the first step give the upper bound over $A$, and \eqref{eq:src:4.1} gives the lower bound.
\end{proof}

\begin{remark}\label{app:PB3:rem6}
By \cref{app:PB3:thm4}, the local algebras with radical Hilbert function $(1,e,h,1)$ and pairing rank $k$, for triples with property (N), form an established class in the sense of \cref{sec:src:15.6}.
So \cref{src:15.6:prop1} applies to finite free algebras whose geometric fibers are products of such local algebras and of local algebras of the other established classes, provided that the number of local factors does not drop under specialization.
\end{remark}

\subsubsection{Weighted points and the two largest second layers}\label{sec:app:PB3:largest}

The positive results of this subsection and the next one are proved with finite sets of points and weights.
Take $n$ points in affine space and weights $\omega_1,\dots,\omega_n$ such that $\sum_j\omega_jf(p_j)=0$ for every polynomial $f$ of degree at most two.
The algebra of functions on the points is split.
If its multiplication is rescaled by powers of a parameter $t$ according to the degrees of a suitable basis, the limit at $t=0$ is a law of type $(1,e,h,1)$ whose cubic array is the weighted sum of the cubes of the points.
So every law whose cubic array is such a moment has optimal rate.
It then remains to show that the moments reach all cubic arrays of the type in question, in every characteristic, and this is where the work lies.
Three general facts are used throughout; we state them before we treat the second layers of dimensions $D_e$ and $D_e-1$.

\paragraph{Three general facts.}
The first fact is a criterion for dominance that holds in every characteristic.

\begin{lemma}\label{app:PB3:lem12}
Let $F$ be a field, let $X$ be a nonempty open subset of an affine space $\A^N$ over $F$, and let $\psi_1,\dots,\psi_M$ be regular functions on $X$.
Suppose that at some point $x_0\in X$ the Jacobian matrix $(\partial\psi_i/\partial x_j)(x_0)$ has rank $M$.
Then $\psi_1,\dots,\psi_M$ are algebraically independent over $F$; equivalently, the morphism $\psi\colon X\to\A^M$ is dominant.
\end{lemma}

\begin{proof}
Each $\psi_i$ is a quotient of polynomials whose denominator does not vanish at $x_0$.
So in the ring of formal power series in $\epsilon_1,\dots,\epsilon_N$ we can expand
\[
\psi(x_0+\epsilon)=\psi(x_0)+J\epsilon+(\text{terms of order at least two}),
\]
where $J$ is the Jacobian matrix at $x_0$; this holds in every characteristic.
Suppose $G(\psi_1,\dots,\psi_M)=0$ for a nonzero polynomial $G$.
Put $\widetilde G(y)=G(y+\psi(x_0))$, a nonzero polynomial, and let $G_d$ be its homogeneous part of lowest degree $d$.
Then $\widetilde G(\psi(x_0+\epsilon)-\psi(x_0))=0$, and the part of order $d$ of this power series is $G_d(J\epsilon)$.
Choose $M$ columns of $J$ that form an invertible matrix $J'$ and set the other $\epsilon_j$ equal to zero.
Then $G_d(J'\epsilon')$ is obtained from the nonzero polynomial $G_d$ by an invertible linear substitution, so it is not zero, a contradiction.
\end{proof}

The second fact is the degeneration.
In it, $P^n$ is the split algebra over a ring $P$, with coordinatewise multiplication, and $\mathbf 1$ is its unit.

\begin{lemma}\label{app:PB3:lem13}
Let $P$ be a nonzero ring and let $\omega\colon P^n\to P$ be a linear form.
Suppose that $P^n$ has a basis $\mathbf 1,v_1,\dots,v_e,w_1,\dots,w_h,\ell'$, with $n=e+h+2$, such that
\begin{enumerate}[label=(\alph*)]
\item $\omega$ vanishes on $\mathbf 1$, on the $v_i$ and on the $w_b$, and $\omega(\ell')=1$;
\item $\omega(v_iv_j)=0$ for all $i,j$.
\end{enumerate}
Write $v_iv_j=\alpha_{ij}\mathbf 1+\sum_a\beta^a_{ij}v_a+\sum_b\gamma^b_{ij}w_b$; by (a) and (b) there is no component along $\ell'$.
Let $C_0$ be the free $P$-module with basis $1,x_1,\dots,x_e,u_1,\dots,u_h,\ell$ and the products
\[
x_ix_j=\sum_b\gamma^b_{ij}u_b,\qquad x_iu_b=\omega(v_iw_b)\,\ell ,
\]
all other products of the elements $x_i$, $u_b$, $\ell$ being zero.
Then $C_0$ is a structural law of type $(1,e,h,1)$ with zero top corrections, its cubic array is $(x_i,x_j,x_l)\mapsto\omega(v_iv_jv_l)$, and $C_0$ has optimal multiplication rate over $P$.
If $P$ is an algebraically closed field, $C_0$ is smoothable.
\end{lemma}

\begin{proof}
Inside $P[t]^n$ consider the free $P[t]$-module $\mathcal R$ with basis
\[
\mathbf 1,\qquad X_i=tv_i,\qquad U_b=t^2w_b,\qquad L=t^3\ell' .
\]
The coordinate of a vector along $\ell'$ is its value under $\omega$, by (a).
We show that $\mathcal R$ is a subalgebra.
By (a) and (b), $X_iX_j=t^2v_iv_j=t^2\alpha_{ij}\mathbf 1+t\sum_a\beta^a_{ij}X_a+\sum_b\gamma^b_{ij}U_b$.
Every other product of two of the elements $X_i$, $U_b$, $L$ has the form $t^dy$ with $d\ge3$ and $y\in P^n$, and $y$ is a combination of $\mathbf 1$, the $v_a$, the $w_b$ and $\ell'$, which equal $\mathbf 1$, $t^{-1}X_a$, $t^{-2}U_b$ and $t^{-3}L$.
So the product lies in $\mathcal R$, and its coefficient along $L$ is $t^{d-3}\omega(y)$.
Hence $\mathcal R$ is a commutative associative $P[t]$-algebra with unit, free on the given basis.
After inverting $t$ it is all of $P[t,t^{-1}]^n$.
At $t=0$ the product $X_iX_j$ becomes $\sum_b\gamma^b_{ij}U_b$, the product $X_iU_b=t^3v_iw_b$ becomes $\omega(v_iw_b)L$, and all other products of the elements $X_i$, $U_b$, $L$ vanish, because for them $d\ge4$.
So the specialization of $\mathcal R$ at $t=0$ is $C_0$, which is therefore associative.
The cubic array of $C_0$ sends $(x_i,x_j,x_l)$ to the coefficient of $\ell$ in $(x_ix_j)x_l$, which is $\sum_b\gamma^b_{ij}\omega(v_lw_b)=\omega(v_lv_iv_j)$ by (a) and (b).

The multiplication tensors of the split algebra $P[t,t^{-1}]^n$ have rank $n$.
By \cref{src:14.9:lem1} the multiplication tensors of $C_0$ have asymptotic rank at most $n$ over $P$, and \eqref{eq:src:4.1} gives equality.
If $P$ is an algebraically closed field, the structure constants of $\mathcal R$ in its basis are polynomials in $t$, the law at every $t_0\ne0$ is isomorphic to $P^n$, and the closure of the split laws is closed; so the law at $t_0=0$, which is $C_0$, is smoothable.
\end{proof}

The third fact concerns the differential of moments.
Let $F$ be an algebraically closed field and let $\Theta$ be a nonempty open subset of an affine space $\A^N$ over $F$, which parametrizes points.
Let $f_1,\dots,f_L$ and $g_1,\dots,g_M$ be regular functions on $\Theta$, called the lower and the upper functions, such that together they are linearly independent.
For $\theta=(\theta_1,\dots,\theta_n)\in\Theta^n$ and $\omega\in F^n$ the moments are $\sum_j\omega_jf_a(\theta_j)$ and $\sum_j\omega_jg_b(\theta_j)$.
Let $n=L+1$.
Suppose that the matrix $E(\theta)=(f_a(\theta_j))_{j,a\le L}$ is invertible, and let $\Lambda_1,\dots,\Lambda_L$ be the Lagrange functions of $\theta_1,\dots,\theta_L$, that is, the combinations of $f_1,\dots,f_L$ with $\Lambda_j(\theta_{j'})=\delta_{jj'}$.
If $\omega_n$ is given, there are unique weights $\omega_1,\dots,\omega_L$ for which all lower moments vanish, namely
\begin{equation}\label{eq:PB3:solvedweights}
\omega_j=-\omega_n\Lambda_j(\theta_n)\qquad(j\le L).
\end{equation}
We call the map that sends $(\theta,\omega_n)$, on the open set where $E(\theta)$ is invertible, to the upper moments with these weights the solved moment map.

\begin{lemma}\label{app:PB3:lem14}
In this situation, let $(\theta,\omega_n)$ be a point at which $E(\theta)$ is invertible and all weights $\omega_1,\dots,\omega_n$ are nonzero.
Suppose that every function $f$ in the span of $f_1,\dots,f_L,g_1,\dots,g_M$ that vanishes at all points $\theta_j$, together with all its first partial derivatives there, is zero.
Then the differential of the solved moment map at $(\theta,\omega_n)$ is onto $F^M$.
\end{lemma}

\begin{proof}
Consider first all weights as independent variables.
The differential of the map $(\theta,\omega)\mapsto$ (lower moments, upper moments) sends $(\delta\theta,\delta\omega)$ to the vector with the entries
\[
\sum_j\delta\omega_j\,h(\theta_j)+\sum_j\omega_j\,dh_{\theta_j}(\delta\theta_j),\qquad h\in\{f_1,\dots,f_L,g_1,\dots,g_M\}.
\]
A linear form on $F^{L+M}$ with coefficients $(\alpha,\beta)$ vanishes on the image if and only if the function $f=\sum_a\alpha_af_a+\sum_b\beta_bg_b$ satisfies $f(\theta_j)=0$ and $\omega_j\,df_{\theta_j}=0$ for all $j$.
Since the weights are nonzero and the functions are linearly independent, the hypothesis gives $(\alpha,\beta)=0$.
So this differential is onto $F^{L+M}$.

Let $\phi\in F^M$.
Choose $(\delta\theta,\delta\omega)$ whose image has lower part zero and upper part $\phi$.
The lower moments, as functions of $(\theta,\omega)$, have the matrix $E(\theta)^{\mathsf T}$ as their Jacobian with respect to $\omega_1,\dots,\omega_L$.
This matrix is invertible, so the vectors on which the differential of the lower moments vanishes are exactly the vectors $(\delta\theta,\delta\omega)$ in which $\delta\omega_1,\dots,\delta\omega_L$ are determined by $\delta\theta$ and $\delta\omega_n$ through the differential of \eqref{eq:PB3:solvedweights}.
Hence the differential of the solved moment map sends $(\delta\theta,\delta\omega_n)$ to $\phi$.
\end{proof}

\paragraph{The full second layer.}
Consider the laws of type $(1,e,D_e,1)$ in which the products of the generators form a basis of the second layer.
Let $U_\Phi$ be the polynomial ring over $\Z$ in variables $\Phi(f)$, one for each cubic monomial $f$ in $x_1,\dots,x_e$, and let $C_\Phi$ be the free $U_\Phi$-module with basis $1$, $x_1,\dots,x_e$, $w_{ij}$ for $i\le j$, and $\ell$, with the products
\[
x_ix_j=w_{ij},\qquad x_iw_{jl}=\Phi(x_ix_jx_l)\,\ell ,
\]
all other products of radical basis elements being zero; here $w_{ji}=w_{ij}$.
Its cubic array is $\Phi$, which is symmetric, so $C_\Phi$ is a structural law, by \cref{sec:src:15.1}.

\begin{lemma}\label{app:PB3:lem15}
Let $F$ be a field, and choose $a_1,\dots,a_e\in F$ different from $0$ and $1$.
Consider the $L_0=1+e+D_e$ points
\[
0,\qquad e_i,\qquad a_ie_i\quad(1\le i\le e),\qquad e_i+e_j\quad(1\le i<j\le e)
\]
of $F^e$, where $e_i$ are the coordinate vectors.
\begin{enumerate}[label=(\roman*)]
\item A polynomial of degree at most two that vanishes at these points is zero.
\item A polynomial of degree at most three that vanishes at these points together with all its first partial derivatives is zero.
\end{enumerate}
\end{lemma}

\begin{proof}
Write $f=f_0+\sum_if_ix_i+\sum_{i\le j}f_{ij}x_ix_j+\sum_{i\le j\le l}f_{ijl}x_ix_jx_l$.

(i) Let $f$ have degree at most two.
Its value at $0$ is $f_0=0$.
On the $i$th axis, $f(se_i)=f_is+f_{ii}s^2$ vanishes for $s=1$ and $s=a_i$, so $f_i+f_{ii}=0$ and $f_i+a_if_{ii}=0$; since $a_i\ne1$, both coefficients vanish.
Then $f(e_i+e_j)=f_{ij}=0$.

(ii) The value and the first derivatives at $0$ give $f_0=0$ and $f_i=0$.
On the $i$th axis, $f(se_i)=f_{ii}s^2+f_{iii}s^3$ vanishes for $s=1$ and $s=a_i$; dividing the second equation by $a_i^2$ we get $f_{ii}+f_{iii}=0$ and $f_{ii}+a_if_{iii}=0$, so $f_{ii}=f_{iii}=0$.
For $j\ne i$ the derivative $\partial_jf$ at $se_i$ is $f_{ij}s+f_{iij}s^2$, where $f_{ij}$ and $f_{iij}$ denote the coefficients of $x_ix_j$ and $x_i^2x_j$; indeed in every other monomial that contains $x_j$, the variable $x_j$ is squared or a third variable occurs.
Its vanishing at $s=1$ and $s=a_i$ gives $f_{ij}=f_{iij}=0$.
So only the coefficients of the products of three distinct variables remain.
For distinct $i,j,l$ the derivative $\partial_lf$ at $e_i+e_j$ is the coefficient of $x_ix_jx_l$, which therefore vanishes.
No division by $2$ or $3$ was used.
\end{proof}

\begin{proposition}\label{app:PB3:prop7}
The law $C_\Phi$ has optimal multiplication rate over $U_\Phi$.
Consequently every specialization of $C_\Phi$ to a nonzero commutative ring has optimal multiplication rate, and every specialization to an algebraically closed field is smoothable.
\end{proposition}

\begin{proof}
Put $n=L_0+1=e+D_e+2$.

Step 1 (the ring of parameters).
Let $P_0$ be the polynomial ring over $\Z$ in the coordinates $p_{j,i}$ of $n$ points $p_1,\dots,p_n$ of affine space of dimension $e$ and in one more variable $\omega_n$, localized at the determinant of the matrix $E$ of the values of the monomials of degree at most two at $p_1,\dots,p_{L_0}$.
Define $\omega_1,\dots,\omega_{L_0}$ by \eqref{eq:PB3:solvedweights}, with the monomials of degree at most two as lower functions.
Then $\sum_j\omega_jf(p_j)=0$ for every polynomial $f$ of degree at most two.
For a cubic monomial $f$ put $\mu(f)=\sum_j\omega_jf(p_j)\in P_0$, and let $P=P_0[1/(\omega_n\mu(x_1^3))]$.

Step 2 (dominance).
Let $F$ be an algebraically closed field.
We show that the morphism from the open subset of $(F^e)^n\times F$ where $\det E\ne0$ to the affine space of cubic arrays, given by $\mu$, is dominant.
Take $p_1,\dots,p_{L_0}$ to be the points of \cref{app:PB3:lem15}.
By part (i) of that lemma, $\det E\ne0$.
Each Lagrange function $\Lambda_j$ is a nonzero polynomial, because it takes the value $1$ at $p_j$.
Choose $p_n$ outside their zero sets, and $\omega_n\ne0$.
Then all weights are nonzero.
By \cref{app:PB3:lem15}(ii), already applied to $p_1,\dots,p_{L_0}$, the hypothesis of \cref{app:PB3:lem14} holds, with the monomials of degree at most two as lower functions and the cubic monomials as upper functions.
So the differential of $\mu$ is onto at this point, and \cref{app:PB3:lem12} gives the dominance.
In particular $\mu(x_1^3)$ is not identically zero over $F$.
Hence $P\otimes F\ne0$, and the homomorphism $U_\Phi\otimes F\to P\otimes F$ that sends $\Phi(f)$ to $\mu(f)$ is injective, since $P\otimes F$ is a localization of the domain $P_0\otimes F$.

Step 3 (purity).
Taking for $F$ an algebraic closure of $\F_p$, we see that $U_\Phi/pU_\Phi\to P/pP$ is injective for every prime number $p$.
The ring $P$ is torsion-free.
By \cref{src:14.8:lem1} the homomorphism $U_\Phi\to P$, $\Phi(f)\mapsto\mu(f)$, is injective and pure as an inclusion of abelian groups.

Step 4 (degeneration).
In $P^n$ let $v_i$ and $w_{ij}$ be the vectors of the values of $x_i$ and $x_ix_j$ at the points, let $\omega$ be the linear form with coefficients $\omega_1,\dots,\omega_n$, and put $\ell'=v_1^3/\mu(x_1^3)$, where $v_1^3$ is the vector of the values of $x_1^3$.
The vectors $\mathbf 1$, $v_i$, $w_{ij}$ and the indicator vector $\chi_n$ of the last point form a basis of $P^n$, since their matrix is block triangular with diagonal blocks $E$ and $1$.
Applying $\omega$ to $v_1^3$ shows that its coefficient along $\chi_n$ is $\mu(x_1^3)/\omega_n$.
So $\ell'=y+\omega_n^{-1}\chi_n$ with $y$ in the span of the lower vectors, and $\mathbf 1,v_i,w_{ij},\ell'$ is a basis as well.
Conditions (a) and (b) of \cref{app:PB3:lem13} hold, and $v_iv_j=w_{ij}$.
By that lemma the law with basis $1,x_i,w_{ij},\ell$ and products $x_ix_j=w_{ij}$, $x_iw_{jl}=\omega(v_iv_jv_l)\ell=\mu(x_ix_jx_l)\ell$ has optimal rate over $P$.
This is the base change of $C_\Phi$ along $U_\Phi\to P$.

Step 5 (conclusion).
By Step 3 and \cref{src:2.5}, $C_\Phi$ has rate at most $n$ over $U_\Phi$, and \eqref{eq:src:4.1} gives equality.
Base change does not increase the asymptotic rank, which gives the second assertion.
Let $F$ be algebraically closed.
By Step 2 the image of the $F$-points of $\Spec P$ in the affine space of cubic arrays is dense, and at each of them the law $C_\Phi$ over $F$ is smoothable, by the last assertion of \cref{app:PB3:lem13} applied over $F$.
The cubic arrays whose law is smoothable form a closed set, so it is the whole space.
\end{proof}

\paragraph{One quadratic relation.}
Now let $e\ge4$.
A law of type $(1,e,D_e-1,1)$ with onto quadratic product has one quadratic relation.
We normalize it so that its coefficient at $x_1x_2$ is $1$.
Let $\mathcal Q'$ be the set of the quadratic monomials other than $x_1x_2$, and write
\[
Q=x_1x_2+\sum_{m\in\mathcal Q'}\rho_m\,m .
\]
A cubic array $\Phi$ is compatible with $Q$ if
\begin{equation}\label{eq:PB3:compatible}
\Phi(x_iQ)=0\qquad(1\le i\le e).
\end{equation}
Let $\Delta(Q)$ be the determinant of the matrix whose entry in row $i$ and column $j$ is the coefficient of $x_1x_2x_j$ in $x_iQ$.
At $Q=x_1x_2$ this matrix is the identity, in every characteristic, so $\Delta(Q)$ is a nonzero polynomial modulo every prime.
Let $U_Q$ be the polynomial ring over $\Z$ in the $\rho_m$ and in variables $\Phi(f)$ for the cubic monomials $f$ not divisible by $x_1x_2$, localized at $\Delta(Q)$.
Over $U_Q$ the conditions \eqref{eq:PB3:compatible} determine the values $\Phi(x_1x_2x_j)$, $1\le j\le e$, by Cramer's rule, so $\Phi$ is a compatible cubic array with values in $U_Q$.
Let $C_Q$ be the free $U_Q$-module with basis $1$, $x_1,\dots,x_e$, $w_m$ for $m\in\mathcal Q'$, and $\ell$, with the products
\[
x_ix_j=w_{x_ix_j}\quad(x_ix_j\ne x_1x_2),\qquad x_1x_2=-\sum_{m\in\mathcal Q'}\rho_m\,w_m,\qquad x_iw_m=\Phi(x_im)\,\ell ,
\]
all other products of radical basis elements being zero.
The cubic array of these data sends $(x_a,x_b,x_c)$ to $\Phi(x_ax_bx_c)$ if $x_ax_b\ne x_1x_2$, and to $-\sum_m\rho_m\Phi(x_cm)=\Phi(x_1x_2x_c)-\Phi(x_cQ)=\Phi(x_1x_2x_c)$ if $x_ax_b=x_1x_2$.
So it is $\Phi$, which is symmetric, and $C_Q$ is a structural law of type $(1,e,D_e-1,1)$.

The points are taken on a quadric that is a graph over the coordinates other than $x_2$.
We use quadrics
\begin{equation}\label{eq:PB3:graphquadric}
q=x_1x_2+\sum_m\kappa_m\,m+\eta_0+\sum_{i=1}^{e}\eta_ix_i ,
\end{equation}
where $m$ runs over the quadratic monomials other than $x_1x_2$ and $x_2^2$, and the $\kappa_m$ and $\eta_i$ are parameters.
We call such a $q$ a graph quadric, and its homogeneous part of degree two $Q_0$.
Since $x_2^2$ does not occur, $q=x_2\lambda_q+\kappa_q$, where $\lambda_q=x_1+\sum_{j\ge3}\kappa_{x_2x_j}x_j+\eta_2$ and $\kappa_q$ do not involve $x_2$.
On the open set $\lambda_q\ne0$ of the space of the coordinates $\theta=(x_1,x_3,\dots,x_e)$, the zero set of $q$ is the graph of $x_2=-\kappa_q/\lambda_q$.
The special graph quadric $x_1x_2-1$ is the hyperboloid $x_1=s$, $x_2=s^{-1}$ with $s\ne0$; we write $y_1,\dots,y_r$ for the coordinates $x_3,\dots,x_e$, so that $r=e-2\ge2$.
On the hyperboloid the monomials not divisible by $x_1x_2$ restrict to Laurent monomials: $x_1^ax_2^by^\gamma$ with $\min(a,b)=0$ becomes $s^{a-b}y^\gamma$.
So the restrictions of the monomials of degree at most three that are not divisible by $x_1x_2$ are distinct Laurent monomials $s^cy^\gamma$ with $\abs c+\abs\gamma\le3$, and they are linearly independent.

\begin{lemma}\label{app:PB3:lem16}
Let $F$ be an infinite field and $e\ge4$, $r=e-2$.
Choose seven distinct nonzero values of $s$, three distinct nonzero values of $s$ for each $i\le r$, and one nonzero value of $s$ for each pair $i<j$.
Consider the following $7+3r+\binom r2$ points of the hyperboloid, written as $(s,y)$: the seven points $(s,0)$; for each $i$ the three points $(s,e_i)$; and for each $i<j$ the point $(s,e_i+e_j)$.
A function in the span of the Laurent monomials $s^cy^\gamma$ with $\abs c+\abs\gamma\le3$ that vanishes at these points together with its first partial derivatives in $s$ and in the $y_i$ is zero.
The number of these points is $L_0-1-(r-2)$, where $L_0=1+e+D_e$.
\end{lemma}

\begin{proof}
Write $f=f_0(s)+\sum_if_i(s)y_i+R$, where $R$ collects the terms of degree at least two in $y$.
The function $f_0$ is a Laurent polynomial with exponents between $-3$ and $3$, and $f(s,0)=f_0(s)$ vanishes at seven distinct nonzero values; so $s^3f_0(s)$, a polynomial of degree at most six, has seven roots and is zero.
Likewise $\partial f/\partial y_i$ at $(s,0)$ is $f_i(s)$, with exponents between $-2$ and $2$, and it vanishes.
So
\[
f=\sum_{i\le j}A_{ij}(s)y_iy_j+\sum_{i\le j\le l}B_{ijl}\,y_iy_jy_l ,
\]
where each $A_{ij}$ has exponents between $-1$ and $1$ and the $B_{ijl}$ are constants.
At $(s,e_i)$ the value of $f$ is $A_{ii}(s)+B_{iii}$ and its derivative in $y_i$ is $2A_{ii}(s)+3B_{iii}$.
Subtracting twice the value from the derivative gives $B_{iii}=0$ in every characteristic, and then $sA_{ii}(s)$, of degree at most two, has three roots; so $A_{ii}=0$.
For $j\ne i$ the derivative in $y_j$ at $(s,e_i)$ is $A_{ij}(s)+B_{iij}$, where $B_{iij}$ is the coefficient of $y_i^2y_j$; it vanishes at three values of $s$, so $A_{ij}$ is constant and $B_{iij}=-A_{ij}$.
Exchanging $i$ and $j$ gives $B_{ijj}=-A_{ij}$.
The value at $(s,e_i+e_j)$ is now $A_{ij}+B_{iij}+B_{ijj}=-A_{ij}$, so $A_{ij}=B_{iij}=B_{ijj}=0$.
Finally, for distinct $i,j,l$ the derivative in $y_l$ at $(s,e_i+e_j)$ is $B_{ijl}$, which therefore vanishes.
No division by $2$ or $3$ was used.
For the count, $L_0-1=e+D_e=r+2+\binom{r+3}{2}$, and $7+3r+\binom r2=L_0-1-(r-2)$.
\end{proof}

\begin{proposition}\label{app:PB3:prop8}
Let $e\ge4$.
The law $C_Q$ has optimal multiplication rate over $U_Q$.
Consequently every specialization of $C_Q$ to a nonzero commutative ring has optimal multiplication rate, and every specialization to an algebraically closed field is smoothable.
\end{proposition}

The proof follows that of \cref{app:PB3:prop7}, with points on a graph quadric.
Two additional steps are needed.
The graph quadrics have no term $x_2^2$, so they do not reach all relations $Q$; a linear change of coordinates repairs this.
And the dominance is proved first at the hyperboloid, with the points of \cref{app:PB3:lem16}, and then carried to a general graph quadric.

\begin{proof}
Put $n=L_0=e+D_e+1$, the length of $C_Q$, so that we use $L=n-1=e+D_e$ base points and one more point.
The lower functions are the restrictions to the graph of the monomials of degree at most two other than $x_1x_2$, and the upper functions are the restrictions of the cubic monomials not divisible by $x_1x_2$.

Step 1 (dominance onto the compatible arrays of a graph quadric).
Let $F$ be an algebraically closed field.
Consider the parameter space $\mathcal S$ of tuples $(\kappa,\eta,\theta_1,\dots,\theta_n,\omega_n)$, where $\kappa,\eta$ are the coefficients of a graph quadric $q$, the $\theta_j$ are values of the coordinates other than $x_2$ with $\lambda_q(\theta_j)\ne0$, and the lower evaluation matrix $E$ at $\theta_1,\dots,\theta_L$ is invertible.
It is an open subset of an affine space.
Let $p_j$ be the point of the graph over $\theta_j$, solve the weights by \eqref{eq:PB3:solvedweights}, and put $\mu(f)=\sum_j\omega_jf(p_j)$ for cubic monomials $f$.
On the graph, $x_1x_2=q-(q-x_1x_2)$ is a combination of the other monomials of degree at most two.
So the weights annihilate all polynomials of degree at most two, and since $x_iq=x_iQ_0+(\text{terms of degree at most two})$ vanishes on the graph, $\mu(x_iQ_0)=0$ for all $i$: the moment array $\mu$ is compatible with $Q_0$.

Consider the map from $\mathcal S$ to the affine space with coordinates $\kappa_m$ and $\mu(f)$ for the cubic monomials $f$ not divisible by $x_1x_2$.
We show that its differential is onto at a point of $\mathcal S$ over the hyperboloid.
The coordinates $\kappa_m$ are among the parameters, so it suffices to show that, for the fixed quadric $x_1x_2-1$, the differential of the solved moment map in the variables $\theta$ and $\omega_n$ is onto.
Choose base points $\theta_1,\dots,\theta_L$ on the hyperboloid such that the points of \cref{app:PB3:lem16} are among them, the matrix $E$ is invertible and the points are distinct.
This is possible: on the irreducible variety of $L$-tuples of points of the hyperboloid, the tuples that contain the points of \cref{app:PB3:lem16} in prescribed places satisfy the conclusion of that lemma, and this conclusion is the nonvanishing of a minor, an open condition, so it holds on a nonempty open set; invertibility of $E$ holds on a nonempty open set because the lower functions are linearly independent, as in the proof of \cref{app:PB3:lem1}(i); and these open sets meet.
The Lagrange functions are nonzero functions on the hyperboloid, so we can choose $\theta_n$ outside their zero sets, and $\omega_n\ne0$; then all weights are nonzero.
\Cref{app:PB3:lem14} gives the surjectivity, and \cref{app:PB3:lem12} shows that the map from $\mathcal S$ is dominant.

Step 2 (all relations).
Let $\mathcal Y$ be the variety of pairs $(Q,\Phi)$, where $Q=x_1x_2+\sum_m\rho_mm$ is a quadratic form with coefficient $1$ at $x_1x_2$ and $\Phi$ is a compatible cubic array.
Since the polynomial ring is a domain, the $e$ forms $x_iQ$ are linearly independent for $Q\ne0$, so $\mathcal Y$ is a vector bundle of rank $C_e-e$ over an affine space, and it is irreducible.
The $F$-points of $\Spec U_Q$ form the open subset of $\mathcal Y$ where $\Delta(Q)\ne0$.
Let $\mathcal Y_0\subseteq\mathcal Y$ be the subvariety of the pairs whose $Q$ has no term $x_2^2$, also a vector bundle over an affine space.
By Step 1 the pairs $(Q_0,\mu)$ obtained from $\mathcal S$ are dense in $\mathcal Y_0$.

For $g\in\GL_e(F)$ and $(Q_0,\Phi_0)\in\mathcal Y_0$ let $Q'(x)=Q_0(g^{-1}x)$ and $\Phi'(f)=\Phi_0(f\circ g)$, and let $\nu$ be the coefficient of $x_1x_2$ in $Q'$.
Where $\nu\ne0$ put $T(Q_0,\Phi_0,g)=(Q'/\nu,\Phi')$.
Then $\Phi'$ is compatible with $Q'/\nu$, since $\Phi'(x_iQ')=\Phi_0((x_i\circ g)\,Q_0)$ is a combination of the values $\Phi_0(x_jQ_0)=0$.
We claim that the image of $T$ is dense in $\mathcal Y$.
Let $(Q,\Phi)\in\mathcal Y$, and suppose that the restriction of $Q$ to the plane spanned by $e_1,e_2$ has nonzero discriminant, if the characteristic is not two, or nonzero coefficient of $x_1x_2$, if it is two.
These conditions define a dense open subset of $\mathcal Y$; at $Q=x_1x_2$ they hold.
Let $B_Q(x,y)=Q(x+y)-Q(x)-Q(y)$ be the polar form of $Q$.
Under the conditions, $B_Q$ is nondegenerate on that plane: its matrix there is $\left(\begin{smallmatrix}2\alpha&\beta\\ \beta&2\gamma\end{smallmatrix}\right)$ when $Q$ restricts to $\alpha x_1^2+\beta x_1x_2+\gamma x_2^2$, with determinant $4\alpha\gamma-\beta^2$.
Since $F$ is algebraically closed, the restriction of $Q$ to the plane has a nonzero zero $f_2$, and by nondegeneracy there is $f_1$ in the plane with $B_Q(f_1,f_2)=1$.
Let $g$ be the matrix with columns $f_1,f_2,e_3,\dots,e_e$; it is invertible.
Then $Q_0(x)=Q(gx)$ has coefficient $Q(f_2)=0$ at $x_2^2$ and $B_Q(f_1,f_2)=1$ at $x_1x_2$.
With $\Phi_0(f)=\Phi(f\circ g^{-1})$ the pair $(Q_0,\Phi_0)$ lies in $\mathcal Y_0$, and $T(Q_0,\Phi_0,g)=(Q,\Phi)$.
This proves the claim.
Hence the map $(s,g)\mapsto T(\text{pair of }s,g)$, from the open subset of $\mathcal S\times\GL_e$ where $\nu\ne0$, has dense image in $\mathcal Y$.

Step 3 (the ring of parameters).
Let $P_1$ be the polynomial ring over $\Z$ in the parameters $\kappa,\eta$, the coordinates $\theta_j$, the variable $\omega_n$ and the entries of a square matrix $g$ of size $e$.
Over its localization at $\prod_j\lambda_q(\theta_j)$ and at $\det E$ define the points $p_j$, the weights and the output points $p'_j=gp_j$.
Let $\nu$ be the coefficient of $x_1x_2$ in $Q_0(g^{-1}x)$, let $Q=Q_0(g^{-1}x)/\nu$, let $E'$ be the matrix of the values at $p'_1,\dots,p'_L$ of the monomials of degree at most two other than $x_1x_2$, and let $\mu'(f)=\sum_j\omega_jf(p'_j)$ for cubic monomials $f$.
Let $P$ be the localization of $P_1$ at the product of $\prod_j\lambda_q(\theta_j)$, $\det E$, $\det g$, $\nu$, $\det E'$, $\Delta(Q)$, $\omega_n$ and $\mu'(x_1^3)$; the elements other than the first six polynomials are rational functions, and we invert their numerators and denominators.
By Steps 1 and 2, for every algebraically closed field $F$ none of these elements vanishes identically over $F$: the first seven are not zero at a point over the hyperboloid with $g=1$, and $\mu'(x_1^3)$ is not identically zero because the image of $T$ is dense in $\mathcal Y$ and $x_1^3$ is not divisible by $x_1x_2$.
So $P\otimes F$ is a nonzero localization of a polynomial ring over $F$, and the image of its $F$-points in $\mathcal Y$ is dense.

The homomorphism $U_Q\to P$ sends $\rho_m$ to the coefficients of $Q$ and $\Phi(f)$ to $\mu'(f)$; this is possible because $\mu'$ is compatible with $Q$ and $\Delta(Q)$ is a unit in $P$.
By the density just shown, $U_Q\otimes F\to P\otimes F$ is injective for every algebraically closed field $F$.
As in Step 3 of the proof of \cref{app:PB3:prop7}, $U_Q\to P$ is injective and pure as an inclusion of abelian groups.

Step 4 (degeneration).
In $P^n$ let $v_i$ and $w_m$, $m\in\mathcal Q'$, be the vectors of the values of $x_i$ and $m$ at the output points $p'_j$, and let $\ell'=v_1^3/\mu'(x_1^3)$.
The weights annihilate all polynomials of degree at most two at the output points, because $p'_j=gp_j$ and composition with $g$ preserves the degree.
As in Step 4 of the proof of \cref{app:PB3:prop7}, the vectors $\mathbf 1,v_i,w_m,\ell'$ form a basis of $P^n$, since $\det E'$ and $\omega_n$ are units, and conditions (a) and (b) of \cref{app:PB3:lem13} hold.
The output points lie on the quadric $\nu Q+\eta'=0$, where $\eta'$ is an affine function.
Hence $v_iv_j=w_{x_ix_j}$ if $x_ix_j\ne x_1x_2$, and $v_1v_2=-\sum_m\rho_mw_m$ plus a combination of $\mathbf 1$ and the $v_i$, with $\rho_m$ the coefficients of $Q$.
By \cref{app:PB3:lem13} the law with products $x_ix_j=w_{x_ix_j}$, $x_1x_2=-\sum_m\rho_mw_m$ and $x_iw_m=\omega(v_iw_m)\ell=\mu'(x_im)\ell$ has optimal rate over $P$.
It is the base change of $C_Q$ along $U_Q\to P$.

Step 5 (conclusion).
This is Step 5 of the proof of \cref{app:PB3:prop7}, with $U_Q$ and $\Spec U_Q$ in place of $U_\Phi$ and the space of cubic arrays.
\end{proof}

\paragraph{Normalized laws with a second layer of dimension $D_e$ or $D_e-1$.}
We now prove case (4) of \cref{app:PB3:thm3}.
The universal normalized law is reduced to the laws $C_\Phi$ and $C_Q$ by a pure localization and a change of basis.
The top corrections are absorbed into the new basis of the second layer, except for one correction on the quadratic relation, which is removed by a shift of a generator.

\begin{proof}[Proof of case (4) of \cref{app:PB3:thm3}]
Let $U=U_{e,h,k}$ be the ring of the universal normalized law $C_U$, with its bases $x_1,\dots,x_e$ and $u_1,\dots,u_h$, and let $\beta$ be its quadratic product.
We use the following specialization of $C_U$, defined over $\Z$, which we call the diagonal witness.
Its active part is the diagonal cubic array, for which $\beta^c_{ab}=1$ if $a=b=c$ and $0$ otherwise.
For $h=D_e$ its inactive components map the $D_e-k$ quadratic monomials other than the active squares $x_1^2,\dots,x_k^2$ bijectively onto $u_{k+1},\dots,u_{D_e}$, and the active squares to zero.
For $h=D_e-1$ they do the same with the $D_e-k-1$ monomials other than the active squares and $x_1x_2$, and map $x_1x_2$ to zero.
Its top corrections are zero.

Case $h=D_e$.
Let $\delta\in U$ be the determinant of the matrix of $\beta$ from the quadratic monomials to the basis $u_1,\dots,u_{D_e}$.
At the diagonal witness this matrix is a permutation matrix, so $\delta$ is not zero modulo any prime, and $U\subset U[1/\delta]$ is pure as an inclusion of abelian groups by \cref{src:14.8:lem1}.
Over $U[1/\delta]$ the products $x_ix_j=\beta(x_ix_j)+\tau_{ij}\ell$, together with $\ell$, form a basis of $W\oplus U[1/\delta]\ell$.
In the basis $1$, $x_i$, $w'_{ij}=x_ix_j$, $\ell$ the law has the products $x_ix_j=w'_{ij}$, $x_iw'_{jl}=x_ix_jx_l=\Phi(x_ix_jx_l)\ell$, with $\Phi$ its cubic array, and all other products of radical basis elements vanish.
So it is the base change of $C_\Phi$ along the homomorphism $U_\Phi\to U[1/\delta]$ given by the cubic array.
By \cref{app:PB3:prop7} it has optimal rate over $U[1/\delta]$, and by \cref{src:2.5} the universal law has optimal rate over $U$.

Case $h=D_e-1$ and $e\ge4$.
Here $x_1$ is active.
Let $\delta_1\in U$ be the determinant of the matrix of $\beta$ from the monomials of $\mathcal Q'$ to the basis $u_1,\dots,u_{D_e-1}$.
Over $U[1/\delta_1]$ the kernel of $\beta$ is free with basis $Q=x_1x_2+\sum_{m\in\mathcal Q'}\rho_mm$, for unique $\rho_m$.
Let $P'=U[1/(\delta_1\Delta(Q))]$.
At the diagonal witness, $\beta$ is bijective from $\mathcal Q'$ onto the basis and $\beta(x_1x_2)=0$, so $Q=x_1x_2$ and $\Delta(Q)=1$.
Hence $\delta_1\Delta(Q)$ is not zero modulo any prime, and $U\subset P'$ is pure.
For $m\in\mathcal Q'$ let $\pi_m$ be the product in the law of the two generators $x_a,x_b$ with $x_ax_b=m$.
Since $\beta(Q)=0$, the element $x_1x_2+\sum_m\rho_m\pi_m$ lies in $P'\ell$; write it as $\tau_Q\ell$.
Replace $x_2$ by $x'_2=x_2-\tau_Qu_1$.
Since $x_1u_1=\ell$, $x_iu_1=0$ for $i\ne1$, $u_1W=0$ and $u_1\ell=0$, this changes only the product $x_1x_2$, which becomes $x_1x_2-\tau_Q\ell$; the products $\pi_m$, the pairing, the quadratic product and the cubic array do not change.
Take $w'_m=\pi_m$ for $m\in\mathcal Q'$.
These elements and $\ell$ form a basis of $W\oplus P'\ell$, and now $x_1x'_2=-\sum_m\rho_mw'_m$ exactly.
The products $x_iw'_m$ are $\Phi(x_im)\ell$, where $\Phi$ is the cubic array, which is compatible with $Q$ by associativity, and all other products of radical basis elements vanish.
So the law over $P'$ is the base change of $C_Q$ along the homomorphism $U_Q\to P'$ that sends $\rho_m$ to $\rho_m$ and $\Phi(f)$ to the value of the cubic array.
By \cref{app:PB3:prop8} it has optimal rate over $P'$, and by \cref{src:2.5} the universal law has optimal rate over $U$.

Case $h=D_e-1$ and $e\le3$.
Then $h\ge\binom e2+1$, since $D_e-1-\binom e2=e-1\ge1$ for $e\ge2$, and $k\le e\le3$, so this case is contained in case (1).
For $e=1$ there is no such triple, since $h=0<k$.

In all cases property (N) follows by base change.
For the smoothability over an algebraically closed field $F$, the localizations above are dense open subsets of $\mathcal N_{e,h,k}(F)$, and their laws are isomorphic to specializations of $C_\Phi$ or $C_Q$, which are smoothable by \cref{app:PB3:prop7,app:PB3:prop8}.
The smoothable laws form a closed subset of $\mathcal N_{e,h,k}(F)$, which is therefore the whole space.
For $e\le3$ the smoothability is part of case (1).
\end{proof}

\subsubsection{Small active rank}\label{sec:app:PB3:moment}

We prove cases (1), (2) and (3) of \cref{app:PB3:thm3}.
The construction starts from a core: a set of $2k+b+2$ weighted points in the space of the $k$ active variables, with $b\in\{0,1\}$, whose weights annihilate the polynomials of degree at most two.
By \cref{app:PB3:lem13} the core gives a law whose cubic array is the moment of the weights, and we show that these moments reach the general cubic array.
For $k\le5$ this rests on exact certificates, one configuration of points for each $k$ and each characteristic.
For $k=6$ a core with one more point is used, which also produces one inactive direction of the quadratic layer.
To this core we add, for each inactive variable, a point on its coordinate axis, and then $h-k-b$ further points of weight zero.
Each further point contributes one inactive direction of the quadratic layer, and the components of the quadratic product along these directions are explicit quadratic functions of the point.
The main work is to show that these components are general enough, which leads to the numerical conditions of the theorem.
Changes of basis then produce arbitrary top corrections, and purity gives the result over every ring.

Throughout, $F$ is an algebraically closed field, $1\le k\le\min(e,h)$, $v=e-k$ is the number of inactive variables, $z=h-k$ is the number of inactive directions of the quadratic layer, and $n=e+h+2$.
The active variables are $x_1,\dots,x_k$ and the inactive ones are $y_1,\dots,y_v$, so that $y_a=x_{k+a}$.
All cubic and quadratic coordinates are values on ordinary monomials.

\paragraph{The reduced form of the problem.}
Recall the coordinates of a normalized law from the beginning of \cref{sec:app:PB3}: the active cubic array $\Phi$ in $x_1,\dots,x_k$; the components of the quadratic product along the inactive vectors $u_{k+1},\dots,u_h$, which we collect into a linear map $E\colon\Sym^2V\to F^z$; and the top corrections $D_0$, a symmetric bilinear form on $V$.
Let $O_\Phi$ be the set of active cubic arrays $\Phi$ with $\Phi(x_1^3)\ne0$ for which the square contraction matrix $(\Phi(x_ix_j^2))_{i,j\le k}$ is invertible.
It is open and not empty: the diagonal array, with $\Phi(x_i^3)=1$ and all other values zero, belongs to it.
For $\Phi\in O_\Phi$ let
\[
K_{\mathrm{act}}(\Phi)=\{Q\in\Sym^2V:\Phi(x_iQ)=0\text{ for }i\le k\},
\]
where $\Phi$ is extended by zero to the cubic monomials that contain an inactive variable.
It has dimension $D_e-k$ and the basis
\[
b_m=m-\sum_{l\le k}\gamma_{m,l}\,x_l^2,
\]
for the quadratic monomials $m$ other than the active squares, where the $\gamma_{m,l}$ are the regular functions of $\Phi$ determined by $\Phi(x_ib_m)=0$, $i\le k$.
For $b=1$ we also consider the subspace $A\subseteq\Hom(K_{\mathrm{act}}(\Phi),F)$ of the linear forms that vanish on all $b_m$ for which $m$ contains an inactive variable; it has dimension $\binom k2$.

The following changes of basis of a normalized law preserve its normalized form.
\begin{enumerate}[label=(\alph*)]
\item An invertible change of the inactive vectors $u_{k+1},\dots,u_h$ by a matrix $G$; it replaces $E$ by $GE$.
\item The replacement of $u_i$, $i\le k$, by $u_i+\zeta_i$ with $\zeta_i$ in the span of the inactive vectors; it replaces $E$ by $E-\sum_{i\le k}\zeta_i\,\Phi(x_i\,\cdot\,)$, where $\Phi(x_i\,\cdot\,)$ is the linear form $Q\mapsto\Phi(x_iQ)$.
\item The replacement of a vector $u_j$ by $u_j+c_j\ell$; it replaces $D_0$ by $D_0-c_j\beta^j$, where $\beta^j$ is the component of the quadratic product along $u_j$.
\item The replacement of a generator $x_i$ by $x_i+\sigma_i$ with $\sigma_i$ in the quadratic layer; it adds $\langle x_i,\sigma_{i'}\rangle+\langle x_{i'},\sigma_i\rangle$ to $D_0(x_i,x_{i'})$, where $\langle x,\sigma\rangle$ is the coefficient of $\ell$ in $x\sigma$, and changes nothing else.
\end{enumerate}
These formulas are checked directly; for (d), $(x_i+\sigma_i)(x_{i'}+\sigma_{i'})=x_ix_{i'}+(\langle x_i,\sigma_{i'}\rangle+\langle x_{i'},\sigma_i\rangle)\ell$ because $W^2=0$, and $\sigma_iW=\sigma_i\ell=0$.
The changes (a) and (b) do not change $\Phi$ or $D_0$, and (c) and (d) change only $D_0$.

\begin{lemma}\label{app:PB3:lem17}
Suppose that $z\ge v(v+1)/2$.
For $\Phi\in O_\Phi$ and for $E$ in a dense open subset of $\Hom(\Sym^2V,F^z)$, the changes (c) and (d) carry the law with data $(\Phi,E,0)$ to the laws with data $(\Phi,E,D_0)$ for every symmetric form $D_0$.
\end{lemma}

\begin{proof}
Since $E$ is arbitrary and $z\ge v(v+1)/2$, for general $E$ the restrictions to $Y\times Y$ of the $z$ components of $E$ span the symmetric bilinear forms on the span $Y$ of the inactive variables.
We reach a given $D_0$ in four steps.
Firstly, by (c) applied to the inactive vectors, we give $D_0$ the prescribed restriction to $Y\times Y$; the other entries change in some way.
Secondly, by (c) applied to the active vectors with constants $c_1,\dots,c_k$, we add $-\sum_ic_i\Phi(x_ix_jx_{j'})$ to $D_0(x_j,x_{j'})$.
This does not change the entries with an inactive argument, because $\Phi$ vanishes on monomials with an inactive variable, and it changes the diagonal entries $D_0(x_j,x_j)$ by $-\sum_ic_i\Phi(x_ix_j^2)$; since the square contraction matrix is invertible, we can prescribe all diagonal entries on the active variables.
Thirdly, by (d) applied to the inactive generators, with $\sigma_{y_a}$ in the span of $u_1,\dots,u_k$, we add the coefficient of $u_i$ in $\sigma_{y_a}$ to $D_0(x_i,y_a)$ for $i\le k$, since $x_iu_j=\delta_{ij}\ell$; the entries on $Y\times Y$ and on the active variables do not change, because the $y_a$ annihilate the quadratic layer.
Fourthly, by (d) applied to the active generators with $\sigma_{x_i}=\sum_{j<i}s_{ij}u_j$, we add $s_{ii'}$ to $D_0(x_i,x_{i'})$ for $i'<i$ and nothing to the diagonal entries or to the entries with an inactive argument.
No division by two occurs.
\end{proof}

By changes (a) and (b) the components $E$ matter only through their restriction to $K_{\mathrm{act}}(\Phi)$.
Indeed, $\Sym^2V$ is the direct sum of $K_{\mathrm{act}}(\Phi)$ and the span of the active squares, and by (b), whose matrix on the active squares is the invertible square contraction matrix, the values of $E$ on the active squares can be changed arbitrarily without changing $E$ on $K_{\mathrm{act}}(\Phi)$.
Let $\mathcal K$ be the variety of pairs $(\Phi,R)$ with $\Phi\in O_\Phi$ and $R\in\Hom(K_{\mathrm{act}}(\Phi),F^z)$, with the coordinates $\Phi$ and $R(b_m)$; it is an open subset of an affine space.

\begin{lemma}\label{app:PB3:lem18}
Let $\mathcal S$ be an irreducible variety and $\mathcal S\to\mathcal N_{e,h,k}(F)$ a morphism whose image consists of laws with zero top corrections and with $\Phi\in O_\Phi$, and suppose that the induced map $\mathcal S\to\mathcal K$, $s\mapsto(\Phi,E|_{K_{\mathrm{act}}(\Phi)})$, is dominant.
If $z\ge v(v+1)/2$, then the laws obtained from the image by the changes (b), (c) and (d) form a dense subset of $\mathcal N_{e,h,k}(F)$.
\end{lemma}

\begin{proof}
Over $O_\Phi$, a law with zero top corrections is determined by $\Phi$, by $E$ on $K_{\mathrm{act}}(\Phi)$ and by the values of $E$ on the active squares, and these are coordinates.
Change (b) adds to the values on the active squares the image of $(\zeta_i)$ under the invertible square contraction matrix and leaves the other coordinates unchanged.
So the laws obtained by (b) from the image are dense in the laws with zero top corrections.
They form a constructible set, which therefore contains a dense open subset; it meets the dense open subset of \cref{app:PB3:lem17}.
By that lemma the changes (c) and (d) then give every top correction, and the resulting set is dense in $\mathcal N_{e,h,k}(F)$.
\end{proof}

\paragraph{Cores.}
Let $s=k+1$.
A configuration is a list of points of $F^k$ with weights.
Its moments are the weighted sums of the values of the monomials, and we write $\mu_{\le2}$ and $\mu_3$ for the moments of the monomials of degree at most two and of degree three.

The configurations with $\mu_{\le2}=0$ are parametrized as follows.
Take $s$ points $p_1,\dots,p_s$ with weights $\alpha_a\ne0$, such that the matrix $P$ with rows $(1,p_a)$ is invertible, and $b\ge0$ points $r_1,\dots,r_b$ with weights $\gamma_c$, and let $R$ be the matrix with rows $(1,r_c)$.
Put
\[
\Sigma=P^{\mathsf T}\diag(\alpha)P-R^{\mathsf T}\diag(\gamma)R ,
\]
a symmetric matrix of size $s$, and require it to be invertible.
Take $s$ further vectors $\tilde z_1,\dots,\tilde z_s$ of $F^s$ and orthogonalize them successively for the symmetric bilinear form with matrix $\Sigma^{-1}$: $\hat z_a$ is $\tilde z_a$ minus the projections on $\hat z_1,\dots,\hat z_{a-1}$.
Require that every $d_a=\hat z_a\Sigma^{-1}\hat z_a^{\mathsf T}$ and every first coordinate $t_a$ of $\hat z_a$ is nonzero, and put $(1,q_a)=\hat z_a/t_a$ and $\beta_a=t_a^2/d_a$.
With $Q$ the matrix with rows $(1,q_a)$ we have $Q\Sigma^{-1}Q^{\mathsf T}=\diag(1/\beta_a)$, hence $Q^{\mathsf T}\diag(\beta)Q=\Sigma$.
So the $2s+b$ points $p_a$, $q_a$, $r_c$ with the weights $\alpha_a$, $-\beta_a$, $-\gamma_c$ satisfy
\[
P^{\mathsf T}\diag(\alpha)P-Q^{\mathsf T}\diag(\beta)Q-R^{\mathsf T}\diag(\gamma)R=0,
\]
which says that their moments of $1$, of the $x_i$ and of the $x_ix_j$ vanish.
This parametrization is rational over $\Z$; it divides only by nonzero pivots, never by two.
We call it the moment chart.

\begin{lemma}\label{app:PB3:lem19}
Let $c_0$ be a configuration of $2s+b$ points with $\mu_{\le2}=0$ whose first $s$ points and next $s$ points have invertible affine matrices and whose first $2s$ weights are nonzero.
Let $\mathcal E$ be a list of further regular functions of configurations, defined near $c_0$.
If the Jacobian matrix of $(\mu_{\le2},\mu_3,\mathcal E)$ with respect to all coordinates and weights of the points has full row rank at $c_0$, then the differential of $(\mu_3,\mathcal E)$, composed with the moment chart, is onto at a point of the chart that maps to $c_0$.
\end{lemma}

\begin{proof}
The chart reaches $c_0$: take $\alpha$ and $-\gamma$ to be the given weights of the first $s$ and of the last $b$ points, and $\tilde z_a=(1,q_a)$, the rows of the given middle points.
Since $\mu_{\le2}=0$, we have $\Sigma=Q^{\mathsf T}\diag(\beta^0)Q$, where $-\beta^0$ are the given middle weights, so $Q\Sigma^{-1}Q^{\mathsf T}=\diag(1/\beta^0)$; the vectors $\tilde z_a$ are already orthogonal, the procedure returns them, and it returns the weights $-\beta^0$.
The same construction works over the ring $F[\epsilon]/(\epsilon^2)$, because the determinants and pivots that are inverted are units there.
Let $\delta$ be a tangent vector with $d\mu_{\le2}(\delta)=0$.
Then $c_0+\epsilon\delta$ is a configuration over $F[\epsilon]/(\epsilon^2)$ with $\mu_{\le2}=0$, so it is the image of chart parameters $\pi_0+\epsilon\pi_1$, and $\delta$ is the image of $\pi_1$ under the differential of the chart.
By the rank hypothesis, every value of the differential of $(\mu_3,\mathcal E)$ is attained by some $\delta$ with $d\mu_{\le2}(\delta)=0$.
\end{proof}

\begin{lemma}\label{app:PB3:lem20}
Over every algebraically closed field the following hold.
\begin{enumerate}[label=(\roman*)]
\item For $1\le k\le5$ and $b=0$, the map from the moment chart to the cubic arrays in $k$ variables given by $\mu_3$ is dominant.
\item For $k=6$ and $b=1$, consider the fifteen points of the chart and the monomials $1$, $x_i$, $x_i^2$ ($i\le6$), $x_1x_2$ and $x_1^3$.
On the open set where these fifteen monomials have an invertible evaluation matrix at the points, let $E_0(m)$ be the coefficient of $x_1x_2$ in the interpolation of the off-diagonal monomial $m$ in these monomials, and let $g$ be one more variable.
Then the map to the pairs formed by the cubic array $\mu_3$ and the fifteen numbers $gE_0(m)$ is dominant.
\end{enumerate}
\end{lemma}

\begin{proof}
For each case there is, in every characteristic, a configuration $c_0$ as in \cref{app:PB3:lem19} at which the Jacobian matrix of $(\mu_{\le2},\mu_3)$, respectively of $(\mu_{\le2},\mu_3,gE_0)$ with $g=1$, has full row rank $\binom{k+3}{3}$, respectively $84+15=99$, and at which, in (ii), the evaluation matrix is invertible.
These configurations are the exact certificates described in \cref{app:PB3:rem7}.
\Cref{app:PB3:lem19,app:PB3:lem12} give the dominance.
\end{proof}

For $1\le k\le5$ we use a core with $b=0$: a configuration of $2k+2$ points in the image of the moment chart whose cubic moment $\Phi$ lies in $O_\Phi$.
Its $2k+2$ points have the invertible evaluation matrix on the monomials $1,x_i,x_i^2,x_1^3$.
Indeed, let a combination $\lambda_0+\sum_i\lambda_ix_i+\sum_i\lambda'_ix_i^2+\lambda''x_1^3$ vanish at the points.
Its moment is $\lambda''\Phi(x_1^3)=0$, so $\lambda''=0$.
The moment of its product with $x_j$ is $\sum_i\lambda'_i\Phi(x_jx_i^2)=0$, so all $\lambda'_i=0$.
The remaining affine function vanishes at the first $s$ points, whose affine matrix is invertible, so it is zero.
For $k=6$ we use a core with $b=1$, in which the evaluation matrix of \cref{app:PB3:lem20}(ii) is invertible and $\Phi\in O_\Phi$.

\paragraph{The extended configuration and its law.}
Fix a core with $b\in\{0,1\}$, of $2k+b+2$ points in $F^k$, and suppose $h\ge k+b$.
Put $z'=h-k-b$.
Embed the core points in $F^e$ with inactive coordinates zero.
For each inactive variable $y_a$ add the point $\epsilon_a$ whose coordinate $y_a$ is $1$ and whose other coordinates are $0$, with weight zero; we call the core points together with these points the base points.
Finally add $z'$ points $w_1,\dots,w_{z'}$ of $F^e$ with weight zero.
There are $n=e+h+2$ points, and the weights still annihilate all polynomials of degree at most two.

In $F^n$ consider the vectors of values of $1$, of $x_1,\dots,x_e$, of the active squares, of $x_1x_2$ if $b=1$, and of $x_1^3$, together with the indicator vectors $\chi_1,\dots,\chi_{z'}$ of the points $w_a$.
They form a basis.
On the base points the indicators vanish, and the inactive coordinates vanish on the core points and are the identity on the points $\epsilon_a$; on the core points the other vectors have the invertible evaluation matrix of the core.
The matrix is therefore block triangular with invertible diagonal blocks.

Now change the basis.
Let $\omega$ be the linear form of the weights, so that $\omega(\text{values of }f)=\Phi(f)$ for cubic $f$, the cubic moment.
Replace the active squares by the combinations $u_1,\dots,u_k$ with $\omega(x_iu_j)=\delta_{ij}$; this uses the inverse of the square contraction matrix.
If $b=1$, replace the vector of $x_1x_2$ by $u'=x_1x_2-\sum_i\omega(x_i\cdot x_1x_2)u_i$, so that $\omega(x_iu')=0$ for $i\le k$.
Replace the vector of $x_1^3$ by $\ell'=x_1^3/\Phi(x_1^3)$.
For an inactive variable $y_a$ we have $\omega(y_a\cdot f)=0$ for every vector $f$, because $y_a$ vanishes on the core points and the other weights are zero; likewise $\omega(x_i\chi_a)=0$.
Conditions (a) and (b) of \cref{app:PB3:lem13} hold for the basis $\mathbf 1$, the $x_i$, the vectors $u_1,\dots,u_k$, $u'$ (if $b=1$), $\chi_1,\dots,\chi_{z'}$, and $\ell'$.
The law $C_0$ of that lemma has the pairing $x_iu_j=\delta_{ij}\ell$ for $i,j\le k$ and zero pairing for all other pairs.
So $C_0$ is a normalized law of type $(1,e,h,1)$ with active rank $k$ and zero top corrections, whose inactive vectors are $u'$ and the $\chi_a$.
Its active cubic array is the core moment $\Phi$, and its cubic array vanishes on the monomials that contain an inactive variable.
By \cref{app:PB3:lem13}, $C_0$ has optimal rate over the ring over which the configuration is defined, and it is smoothable if this ring is $F$.

We describe the inactive components $E$ of $C_0$ on $K_{\mathrm{act}}(\Phi)$.
Let $K_2$ be the set of quadratic forms $Q$ whose vector of values at the base points is the vector of values of an affine function $\ell_Q$; then $\ell_Q$ is unique, since the affine functions are linearly independent on the base points.
If $b=0$, then $K_2=K_{\mathrm{act}}(\Phi)$; if $b=1$, then $K_2$ is the kernel in $K_{\mathrm{act}}(\Phi)$ of the component of $E$ along $u'$.
For $Q\in K_2$ the vector of values of $Q-\ell_Q$ vanishes at the base points, so it is $\sum_a(Q(w_a)-\ell_Q(w_a))\chi_a$.
Hence the components of $E$ along the $\chi_a$ restrict on $K_2$ to the linear forms
\begin{equation}\label{eq:PB3:psi}
\psi_{w_a}(Q)=Q(w_a)-\ell_Q(w_a)\qquad(Q\in K_2),
\end{equation}
and the component along $u'$, when $b=1$, is the form $E_0$ of \cref{app:PB3:lem20}(ii) on the active off-diagonal monomials and zero on the monomials with an inactive variable.
For the last assertion note that the coefficients on the core basis of the values of a quadratic monomial are its interpolation coefficients on the core points, because the inactive coordinates and the indicators vanish there; and a monomial with an inactive variable has the values of an affine function at the base points.
So the component along $u'$ lies in the subspace $A$.
If $Q=\sum_mc_mb_m$ is written in the basis of $K_2$ or $K_{\mathrm{act}}(\Phi)$, the leading homogeneous part of $\psi_w(Q)$ as a function of $w$ is $Q(w)$, and the other terms have degree at most one.

\paragraph{Rows from the extra points.}
The components along the $\chi_a$ form an array of $z'$ rows $\psi_{w_1},\dots,\psi_{w_{z'}}$ on $K_2$, which may be mixed by change (a).
The next lemma is the tool for the dominance of such arrays.

\begin{lemma}\label{app:PB3:lem21}
Let $\psi\colon F^e\to F^t$ be a polynomial map whose values span $F^t$.
Suppose that at some point $w^*$ the span of the value $\psi(w^*)$ and of the image of the differential of $\psi$ at $w^*$ has dimension at least $a$, and let $z'$ satisfy $t-a+1\le z'\le t$.
Then the map
\[
(w_1,\dots,w_{z'},G)\longmapsto G\begin{pmatrix}\psi(w_1)\\ \vdots\\ \psi(w_{z'})\end{pmatrix},\qquad G\in\GL_{z'},
\]
to the space of $z'\times t$ matrices has a surjective differential at some point, and it is dominant.
\end{lemma}

\begin{proof}
At $G=1$ the differential sends $(\delta w,\delta G)$ to the matrix whose row $j$ is $\sum_a\delta G_{ja}\psi(w_a)+d\psi_{w_j}(\delta w_j)$.
The variables $\delta w_j$ and $\delta G_{j\cdot}$ that enter row $j$ enter no other row.
So the differential is onto if, for every $j$, the values $\psi(w_a)$ for all $a$ together with the image of $d\psi_{w_j}$ span $F^t$.
For a fixed $j$ this holds at some point: take $w_j=w^*$, and choose the other $z'-1\ge t-a$ points such that their values span $F^t$ modulo the span of $\psi(w^*)$ and the image of $d\psi_{w^*}$, which is possible because the values of $\psi$ span $F^t$.
For each $j$ the condition is open, and the space of tuples of points is irreducible, so the finitely many conditions hold at a common point.
\Cref{app:PB3:lem12} gives the dominance.
\end{proof}

We apply the lemma to $\psi_w$ on $K_2$, written in coordinates by a basis of $K_2$, with $t=\dim K_2=D_e-k-b$.
The values of $\psi$ span $F^t$, because the homogeneous parts of its coordinates are linearly independent quadratic forms.

\begin{lemma}\label{app:PB3:lem22}
\begin{enumerate}[label=(\roman*)]
\item Let $\Phi$ be the diagonal array, let $b=0$, or let $b=1$ and let the component along $u'$ be the form on $K_{\mathrm{act}}(\Phi)$ that is $1$ on $x_1x_2$ and $0$ on the other monomials $m=b_m$.
Then $K_2$ is spanned by the quadratic monomials other than the active squares and, if $b=1$, other than $x_1x_2$.
For the homogeneous map $q(w)=(m(w))_m$ over these monomials, the span of the value and of the differential at a general point has dimension at least $\min(e,t)$.
\item Let $k\ge2$ and $v\ge1$, and let the core be arbitrary.
Then for the map $\psi_w$ of \eqref{eq:PB3:psi} the span of the value and of the differential at a general point has dimension at least $e+1$.
\end{enumerate}
\end{lemma}

\begin{proof}
(i) For the diagonal array, $\Phi(x_iQ)$ is the coefficient of $x_i^2$ in $Q$, so $K_{\mathrm{act}}(\Phi)$ is spanned by the monomials other than the active squares, and $K_2$ as stated.
Suppose first $e\ge3$.
The off-diagonal monomials of $K_2$ are the edges of a graph on the $e$ variables, the complete graph, minus the edge $x_1x_2$ if $b=1$.
In the second case $k=6$, so the graph has at least six vertices.
In both cases the graph is connected and contains a triangle.
At a point $w$ with all coordinates nonzero put $r_i=\delta w_i/w_i$; the differential of the edge $x_ix_j$ is $w_iw_j(r_i+r_j)$.
If the characteristic is not two, a vector in the kernel of the differential of the edge coordinates has $r_i+r_j=0$ on every edge; along a triangle this gives $2r_i=0$, and by connectedness all $r_i=0$.
So the differential has rank $e$ on the edge coordinates.
If the characteristic is two, the kernel consists of the vectors with all $r_i$ equal, so the rank is $e-1$; and the value is not in the image, since $r_i+r_j=1$ on the three edges of a triangle would give $0=3\cdot1$ after summation.
In both cases the span on the edge coordinates has dimension at least $e$, and the other coordinates of $K_2$ cannot decrease it.
For $e=2$ and $k=1$ the coordinates are $w_1w_2$ and $w_2^2$; the differential has the rows $(w_2,w_1)$ and $(0,2w_2)$, which have rank two if the characteristic is not two, and if it is two the value $(w_1w_2,w_2^2)$ is not in the span of the first row; so the span has dimension two.
For $e=k=2$ there is the single coordinate $w_1w_2$, whose value is nonzero; for $e=1$ we have $t=0$.

(ii) Suppose first $v\ge2$.
The monomials $x_iy_a$ with $x_i\ne y_a$ vanish at all base points, so they lie in $K_2$ with $\ell_Q=0$.
The square $y_a^2$ has at the base points the values of $y_a$, so it lies in $K_2$ with $\ell_Q=y_a$.
So among the coordinates of $\psi_w$ are the products $w_iw_a$ over the edges with an inactive endpoint and the functions $w_a^2-w_a$.
The graph of these edges is connected and contains a triangle, formed by two inactive variables and any third variable.
As in (i), the differential of the edge coordinates is injective if the characteristic is not two, and has the one-dimensional kernel of the vectors $\delta w=\rho w$ if it is two; in that case the differential $-\delta w_a$ of $w_a^2-w_a$ is not zero on this kernel at a point with nonzero coordinates.
So the differential has rank $e$.
If the characteristic is two, the edge part of the value is not in the image, as in (i).
Otherwise the equations $r_i+r_j=1$ on the edges have the unique solution $r_i=1/2$, that is, $\delta w=w/2$, and then the differential of $w_a^2-w_a$ is $(2w_a-1)w_a/2$, which differs from the value $w_a^2-w_a$ by $w_a/2\ne0$.
So the value is not in the image of the differential, and the span has dimension $e+1$.

Suppose now $v=1$, with the inactive variable $y$.
The coordinates $x_iy$, $i\le k$, and $y^2-y$ have the differentials $x_iy(r_i+r_y)$ and $(2y-1)\delta y$, and these vanish together only for $\delta w=0$ at a point where all coordinates and $2y-1$ are nonzero; so the differential has rank $e$.
The value is in the image only for the variation with $\delta y/y=(y-1)/(2y-1)$ and $\delta x_i/x_i=y/(2y-1)$.
The purely active quadratic forms whose class in the quadratic layer of the core vanishes form a space of dimension at least $\binom{k+1}{2}-k-b>0$, because $k\ge2$ and $b=1$ only for $k=6$.
Let $Q$ be such a form.
At the core points its values are those of an affine function $c+L(x)$ in the active variables, and $Q$ vanishes at the point $\epsilon_1$, so $Q\in K_2$ with $\ell_Q=c+L(x)-cy$.
The coordinate $\psi_w(Q)=Q(x)-L(x)-c+cy$ has, for the variation above, a derivative that differs from its value by
\[
\frac{Q(x)+(y-1)L(x)-c\,(y-1)^2}{2y-1},
\]
by Euler's identity for the homogeneous forms $Q$ and $L$.
Its numerator contains the nonzero term $Q(x)$ of degree two in the active variables, so it is not zero at a general point.
Hence the value is not in the image of the differential, and the span has dimension $e+1$.
\end{proof}

\paragraph{Proof of cases (1) to (3).}
The dominance needed in \cref{app:PB3:lem18} comes first, and then the conclusion.

\begin{proposition}\label{app:PB3:prop9}
Let $(e,h,k)$ be in one of the cases (1), (2), (3) of \cref{app:PB3:thm3}.
Let $\mathcal S$ be the irreducible variety of the following data: the parameters of the moment chart of a core, with $b=0$ for $k\le5$ and $b=1$ for $k=6$; points $w_1,\dots,w_{z'}$ of $F^e$; and a matrix $G\in\GL_z$.
Let $\mathcal S\to\mathcal N_{e,h,k}(F)$ send these data to the law $C_0$ of the extended configuration, with its inactive vectors changed by $G$, on the open subset where the cubic moment lies in $O_\Phi$ and the core basis is invertible.
Then the induced map $\mathcal S\to\mathcal K$ is dominant.
\end{proposition}

\begin{proof}
The map to the coordinates $\Phi$ depends only on the chart parameters, and it is dominant by \cref{app:PB3:lem20}.
By \cref{app:PB3:lem12} it suffices to find a point of $\mathcal S$ at which the differential to $\mathcal K$ is onto, and by the triangular shape it suffices that at this point the differential of the core part onto the coordinates $\Phi$ is onto, and that the differential in the variables $w,G$ onto the coordinates $R(b_m)$ is onto.

Case $b=0$, $k\le5$, with $K_2=K_{\mathrm{act}}(\Phi)$ and $z=z'$.
The coordinates of $R$ are the entries of $G(\psi_{w_a}(b_m))_{a,m}$.

Suppose $h\ge\binom e2+1$, so that $z'\ge t-e+1$ with $t=D_e-k$.
Consider first the homogeneous rows $q(w_a)$ in place of $\psi_{w_a}$, which depend on the core only through $\Phi$.
By \cref{app:PB3:lem22}(i) and \cref{app:PB3:lem21}, with $a=\min(e,t)$, the differential in $(w,G)$ of the homogeneous row map is onto at some point over the diagonal array.
This is the nonvanishing of a minor, a rational function of $\Phi$, the $w_a$ and $G$, so it holds on a dense open subset of $O_\Phi\times(F^e)^{z'}\times\GL_z$.
Since the map from the chart to $\Phi$ is dominant, there is a point of $\mathcal S$ at which both differentials, for the core and for the homogeneous rows, are onto.
To pass to the actual rows, replace $w_a$ by $w_a/\lambda$ and the rows by $\lambda^2$ times themselves.
The resulting map is polynomial in $\lambda$, and at $\lambda=0$ it is the homogeneous row map, because the terms of $\psi_w$ of degree at most one in $w$ are multiplied by $\lambda$ or $\lambda^2$.
A maximal minor of its Jacobian matrix that is nonzero at $\lambda=0$ is nonzero for some $\lambda_0\ne0$.
At $\lambda_0$ the map differs from the actual one by invertible linear changes of the variables $w_a$ and of the coordinates of $R$, so the actual differential is onto at the corresponding point.

Suppose $h=\binom e2$, $2\le k\le5$ and $e>k$, so that $z'=t-e$.
By \cref{app:PB3:lem22}(ii) and \cref{app:PB3:lem21} with $a=e+1$, for every core with $\Phi\in O_\Phi$ the differential in $(w,G)$ of the actual row map is onto at some point.
Take a core at which the differential to $\Phi$ is onto.

Case (3) with $e=k\le5$.
The case $z=0$ is the core alone.
If $h\ge\binom e2+1$, the first argument applies.
The remaining triples are $(e,h)=(4,5),(4,6)$ and $(5,7),(5,8),(5,9),(5,10)$, that is, $e=k=4$ with $z=1,2$ and $e=k=5$ with $2\le z\le5$.
For them, \cref{app:PB3:rem7} supplies, in every characteristic, a configuration of the core points and of the $z$ extra points at which the Jacobian matrix of the moments of degree at most three of the core, together with the entries of $G$ times the residual array, has full row rank $\binom{k+3}{3}+z\binom k2$.
The residual array consists of the values at the extra points of $m$ minus its interpolation on the core points in the monomials $1,x_i,x_i^2,x_1^3$, for the off-diagonal monomials $m$.
For a configuration with $\mu_{\le2}=0$ this interpolation has no term $x_1^3$, since the moment of $m$ is zero, so the residual of $m$ at $w$ is $\psi_w(b_m)$.
\Cref{app:PB3:lem19}, with the residual array in the role of $\mathcal E$, gives the surjectivity.

Case $b=1$, $k=6$.
Here $z=z'+1$, the first inactive vector is $u'$ and its row is $E_0$, which lies in $A$.
Let $\mathcal K_A\subseteq\mathcal K$ be the subvariety of the pairs $(\Phi,R)$ whose first row lies in $A$.
To begin, we show that the map from $\mathcal S$, with $G$ restricted to the matrices that multiply the first row by a nonzero scalar and change the other rows by adding multiples of the first row and by an invertible matrix, is dominant onto $\mathcal K_A$.
By \cref{app:PB3:lem20}(ii), where the scalar $g$ is the factor of the first row, the pairs formed by $\Phi$ and the first row are dense in the pairs formed by an array and a form in $A$.
On $K_2=\ker E_0$ the other rows are $\psi_{w_a}$, and adding multiples of the first row changes them freely on a complement of $K_2$ in $K_{\mathrm{act}}(\Phi)$.
For the rows on $K_2$ we argue as in the case $b=0$, with $t=D_e-7$: under $h\ge\binom e2+1$ we use \cref{app:PB3:lem22}(i) at the specialization described there, which is a point of the closure of the pairs $(\Phi,E_0)$, and the substitution $w\mapsto w/\lambda$; under $h=\binom e2$ and $e>6$ we use \cref{app:PB3:lem22}(ii).
In both cases the condition of \cref{app:PB3:lem21} is $z'\ge t-e+1$ or $z'\ge t-e$, which is $h\ge\binom e2+1$ or $h\ge\binom e2$.
This proves the dominance onto $\mathcal K_A$.

Now allow all of $\GL_z$.
A general $R\in\Hom(K_{\mathrm{act}}(\Phi),F^z)$ has rank $z$, and its row space, of dimension $z$ in a space of dimension $D_e-6$, meets the subspace $A$, of dimension $15$, in dimension at least $z+15-(D_e-6)=15-(D_e-h)$.
This is positive because $D_e-h\le14$.
So $R$ has a nonzero combination of rows in $A$, and an invertible change of rows makes it the first row; then $R=G^{-1}R'$ with $(\Phi,R')\in\mathcal K_A$.
Hence the image is dense in $\mathcal K$.
For $e=k=6$ the subspace $A$ is all of $\Hom(K_{\mathrm{act}}(\Phi),F)$, and for $h=7$ there are no extra points: this is the core of \cref{app:PB3:lem20}(ii) alone.
\end{proof}

\begin{proof}[Proof of cases (1) to (3) of \cref{app:PB3:thm3}]
Step 1 (the condition of \cref{app:PB3:lem17}).
We check $z\ge v(v+1)/2$.
In case (3) we have $v=0$.
If $h\ge\binom e2+1$, then
\[
z-\frac{v(v+1)}2\ge\binom e2+1-k-\binom{e-k+1}{2}=(k-1)\Bigl(e-\frac{k+2}{2}\Bigr)\ge0 .
\]
If $h=\binom e2$, $k\ge2$ and $e>k$, the left side is at least $(k-1)(e-(k+2)/2)-1\ge(k-1)k/2-1\ge0$.

Step 2 (the ring of parameters).
Let $P_1$ be the polynomial ring over $\Z$ in the parameters of the moment chart, the coordinates of the points $w_a$, the entries of $G$, the entries of the vectors $\zeta_i$ of change (b), and the constants of the changes (c) and (d) in the four steps of the proof of \cref{app:PB3:lem17}.
Let $P$ be its localization at the denominators of the moment chart, at $\det G$, at $\Phi(x_1^3)$, at the determinant of the square contraction matrix, at the evaluation determinant of the core, and, for $k=6$, at the evaluation determinant of \cref{app:PB3:lem20}(ii).
The law $C_0$ of the extended configuration is defined over $P$, and so is its transform by the changes (a) to (d).
It is a normalized law of type $(1,e,h,1)$ with active rank $k$ over $P$, so it is the base change of the universal normalized law along a homomorphism $U_{e,h,k}\to P$.
By \cref{app:PB3:lem13} it has optimal rate over $P$, since changes of basis do not change the rate.

Step 3 (purity).
Let $F$ be an algebraically closed field.
The inverted elements are not identically zero over $F$: the denominators of the chart and the evaluation determinants do not vanish at the configurations of \cref{app:PB3:rem7}, and $\Phi(x_1^3)$ and the square contraction determinant are not identically zero because the cubic moment map is dominant.
So $P\otimes F$ is a nonzero localization of a polynomial ring over $F$.
By \cref{app:PB3:prop9,app:PB3:lem18,app:PB3:lem17} the image of the $F$-points of $\Spec P$ in $\mathcal N_{e,h,k}(F)$ is dense.
So $U_{e,h,k}\otimes F\to P\otimes F$ is injective.
Taking for $F$ algebraic closures of the prime fields, we see that $U_{e,h,k}/pU_{e,h,k}\to P/pP$ is injective for every prime number $p$, and $P$ is torsion-free.
By \cref{src:14.8:lem1} the inclusion $U_{e,h,k}\subset P$ is pure as an inclusion of abelian groups.
By \cref{src:2.5} the universal normalized law has optimal rate over $U_{e,h,k}$, and property (N) follows by base change.

Step 4 (smoothability).
Over $F$ the laws at the image points are isomorphic to laws $C_0$ over $F$, which are smoothable by \cref{app:PB3:lem13}.
They are dense in $\mathcal N_{e,h,k}(F)$, and the smoothable laws form a closed subset.
\end{proof}

\begin{remark}\label{app:PB3:rem7}
The finite computations used in \cref{app:PB3:lem20} and in the case $e=k\in\{4,5\}$ of \cref{app:PB3:prop9} are exact certificates in the directory \texttt{28\_round7\_sources} of the certificate archive, in the following files:
\begin{itemize}
\item the cores of \cref{app:PB3:lem20}(i) for $k\le4$:\\ \texttt{continuation\_round7\_cubic\_moment\_small\_certificates.jsonl};
\item the core for $k=5$:\\ \texttt{continuation\_round7\_cubic\_moment\_certificate.json};
\item the configurations with extra points:\\ \texttt{continuation\_round7\_extra\_moment\_certificates.jsonl};
\item the core of \cref{app:PB3:lem20}(ii):\\ \texttt{continuation\_round7\_weighted\_moment\_certificate.jsonl}.
\end{itemize}
The independent verifiers are the programs \texttt{continuation\_round7\_verify\_cubic\_moment.py} and \texttt{continuation\_round7\_verify\_extended\_moments.py} in the same directory.

Each line of these files contains one or two configurations with rational points and weights.
For such a configuration the verifier checks that the moments of degree at most two vanish, that the first $2k+2$ weights are nonzero, that the affine matrices of the first $k+1$ and of the next $k+1$ points are invertible, and, for the extended charts, that the basis evaluation matrix is invertible.
It forms the Jacobian matrix: its rows are the moments of the monomials of degree at most three in the $k$ variables, followed for the extended charts by the entries of the array of \cref{app:PB3:prop9} or of the row $gE_0$; its columns are the derivatives with respect to the weight and the $k$ coordinates of each point, followed by the coordinates of the extra points and the entries of $G$.
The derivatives are computed exactly with dual numbers, the extended outputs by Gaussian elimination over the dual numbers.
The verifier computes, with rational arithmetic and fraction-free elimination, one square minor of full size, whose columns are listed in the file.
It multiplies the numerators of this minor, of the two affine determinants, of the basis determinant and of the first $2k+2$ weights by a common denominator of all data, and obtains a nonzero integer $C$.
For a prime number $p$ that does not divide $C$, the configuration reduces modulo $p$ to a configuration with all required properties and with a nonzero minor of full size.
The verifier computes the greatest common divisor of the integers $C$ of the configurations of one line, factors it completely, and for each prime divisor $p$ checks a separate configuration over $\F_p$, or over $\F_8=\F_2[t]/(t^3+t+1)$ or $\F_9=\F_3[t]/(t^2+1)$, by exact elimination: it checks the moment equations, the invertibility conditions and the full rank of the Jacobian matrix.
So every characteristic, including zero, has a configuration with full rank.
The exceptional primes are:
\begin{center}
\begin{tabular}{@{}llll@{}}
\toprule
core or extension & rank & configurations & exceptional primes\\
\midrule
$k=1$ & $4$ & $1$ & $3$\\
$k=2$ & $10$ & $1$ & $2,3,5,7,11$\\
$k=3$ & $20$ & $1$ & $2,3,5,11,19,43$\\
$k=4$ & $35$ & $2$ & $2,3,7,11,31$\\
$k=5$ & $56$ & $2$ & $2,3,5,7,13,19,47$\\
$k=4$, $z=1$ & $41$ & $2$ & $2,3,5,7,11,17$\\
$k=4$, $z=2$ & $47$ & $2$ & $2,3,5,7,17,127$\\
$k=5$, $z=2$ & $76$ & $2$ & $2,3,5,7,13,67,79$\\
$k=5$, $z=3$ & $86$ & $2$ & $2,3,5,7,17,71$\\
$k=5$, $z=4$ & $96$ & $2$ & $2,3,5,7,11$\\
$k=5$, $z=5$ & $106$ & $2$ & $2,3,5,7,19$\\
$k=6$, $b=1$ & $99$ & $2$ & $2,3,5,7,11,53,79$\\
\bottomrule
\end{tabular}
\end{center}
For instance, for $k=1$ the configuration is the four points $0,1,-1,2$ of the line with the weights $1,-1,-1/3,1/3$.
Its moments of $1$, $x$, $x^2$ vanish, its cubic moment is $2$, the two affine determinants are $1$ and $3$, the minor on the columns of the weight and the coordinate of the first two points is $-1$, and $C=9$; the prime $3$ is covered by a configuration over $\F_9$.
The computations establish the existence of the configurations with full rank, which is what the proofs use.
They do not establish anything about other configurations, and the sampled ranks that were observed in other parameter counts are not used.
\end{remark}

\section{Two and three top directions: complete proofs}\label{sec:app:PC}

This appendix completes the proof of \cref{src:15.3}, which was given in outline in \cref{sec:src:15.3}.
The theorem concerns structural laws of type $(1,e,D_e-c,g)$ whose top layer has rank two or three, and it puts no rank condition on the quadratic product or on the pairing.
Its proof has two parts, and the appendix has one subsection for each.

In \cref{sec:src:15.3} the laws with onto quadratic product and independent consequences were called the charts.
\Cref{sec:app:PC1} proves the theorem on the charts.
It carries out Step~1 of the outline: the universal law on a chart is exhibited as a limit of function algebras of finite sets of points, and the bound on the multiplication rate is brought back to the coefficient ring of the universal law by descent along an extension that is pure as an inclusion of abelian groups.
\Cref{sec:app:PC2} carries out the passage from the charts to all structural laws, which is the content of Steps~2 to~5 of the outline, and the passage to algebras whose geometric fibers are local, which is Step~6.

\subsection{The charts}\label{sec:app:PC1}

We prove \cref{src:15.3} for the structural laws that have onto quadratic product and satisfy the condition of independent consequences of \cref{src:15.1:def2}.
The two theorems of this subsection take the place of Step~1 of the outline in \cref{sec:src:15.3}.
The first covers the ranges (a) and (b) of \cref{src:15.3}, and the second covers the four additional pairs of (c).

\begin{theorem}\label{app:PC1:charts}
Let $A$ be a nonzero commutative ring, and let $A1\oplus V\oplus W\oplus L$ be a structural law of type $(1,e,D_e-c,g)$ over $A$ that has onto quadratic product and satisfies the condition of independent consequences.
Its top corrections are arbitrary.
Suppose that one of the following holds:
\begin{enumerate}[label=(\alph*)]
\item $g=2$, $0\le c\le 6$ and $e\ge\max(1,2c)$;
\item $g=3$, $c=0$ and $e\ge1$.
\end{enumerate}
Then the law has optimal multiplication rate over $A$.
If $A$ is a field, the law is geometrically smoothable.
\end{theorem}

\begin{theorem}\label{app:PC1:extra}
The conclusions of \cref{app:PC1:charts} hold also for $g=3$ and
\[
(e,c)=(6,1),\ (6,2),\ (7,1),\ (8,1).
\]
\end{theorem}

When $c=0$ the hypothesis says that $\beta$ is an isomorphism.
In both theorems the hypotheses concern the graded quadratic product $\beta$ only.
Nothing is assumed about the pairing $\mu$, about the rank of the cubic map, or about the top corrections.
The theorems hold in every characteristic.
For $c\le1$ in \cref{app:PC1:charts} the proof is carried out by hand.
For $2\le c\le6$, and for \cref{app:PC1:extra}, the proof ends in exact computations of ranks over finite fields and of integer determinants.
We say in each case which matrices are computed and what the result is, and \cref{app:PC1:rem1,app:PC1:rem2,app:PC1:rem3} name the files that hold the data.

The proofs follow the pattern of the proof of \cref{src:15.1}.
Let $n=1+e+h+g$ be the length of the law, with $h=D_e-c$.
We take $n$ points of affine space of dimension $e$ over a ring $P$.
Their algebra of functions $P^n$ is split.
We scale the functions of degree $d$ by $t^d$, and we arrange that the scaled functions span a subalgebra over $P[t]$.
The fiber of this subalgebra at $t=0$ is a structural law, and after $t$ is inverted the subalgebra is split.
The Laurent specialization lemma, \cref{src:14.9:lem1}, then bounds the multiplication rate of the fiber at $t=0$ by $n$.

The fiber at $t=0$ must have a top layer of rank $g$, which is far less than the number of cubic monomials.
In the construction used for \cref{app:PC1:charts} the top layer is spanned by $g$ combinations of the indicator functions of $g$ of the points, which we call the extra points.
Each point carries a weight, a vector with $g$ coordinates.
The cubic map of the law at $t=0$ sends a cubic monomial to the weighted sum of its values at the points, which we call its moment.
The weights are chosen so that the moments of all monomials of degree at most two vanish, and this is what makes the scaled functions a subalgebra.
When the law has quadratic relations, the points lie on $c$ quadrics whose leading forms are the relations.

The laws obtained in this way from points over a field must then be shown to be general among the laws of a chart, and this in every characteristic.
We show that the differential of the map from the configurations of weighted points to the laws is onto at one configuration, which we call a witness.
From a witness in each characteristic we get that the coefficient ring $U$ of the universal law of the chart is contained in the ring $P$ of configurations, and that the inclusion is pure as an inclusion of abelian groups.
\Cref{src:2.5} returns the bound from $P$ to $U$.
The search for witnesses takes up most of the subsection.
The dual form of the condition on a witness is a statement about interpolation: a polynomial map of degree at most three with $g$ components that vanishes at all points, and whose derivatives satisfy one linear condition for each point and each direction, must be zero.

The subsection is organized as follows.
\Cref{sec:app:PC1:laws} describes the charts and their universal laws, and reduces both theorems to statements about the universal laws.
\Cref{sec:app:PC1:points} contains the construction with weighted points and the descent from witnesses.
\Cref{sec:app:PC1:c0} gives the witnesses for $c=0$ and up to three top directions.
\Cref{sec:app:PC1:hyp} introduces the products of hyperboloids on which the points lie when $c\ge1$, and gives the witnesses for $c=1$ and $c=2$.
\Cref{sec:app:PC1:ext} gives the witnesses for $3\le c\le6$; there the two extra points are moved towards a subvariety of smaller dimension, and for $c=5,6$ the constant and linear coefficients of the quadrics are varied as well.
\Cref{sec:app:PC1:shift} removes the top corrections for $g=2$ and proves \cref{app:PC1:charts}.
\Cref{sec:app:PC1:kernel} proves \cref{app:PC1:extra} by a variant of the construction that has no weights.

We fix the following conventions.
The integers $e\ge1$, $c\ge0$ and $g\ge1$ satisfy $c\le D_e$ and $ce\le C_e$, and we put
\[
h=D_e-c,\qquad \nu=C_e-ce,\qquad n_0=1+e+h,\qquad n=n_0+g .
\]
A monomial is a monomial in the variables $x_1,\dots,x_e$.
For a ring $R$ we write $R[x]$ for the polynomial ring $R[x_1,\dots,x_e]$ and $S_d(R)$ for the free $R$-module with basis the monomials of degree $d$.
When a structural law over $R$ comes with a basis $x_1,\dots,x_e$ of its first layer $V$, we identify $\Sym^2V$ with $S_2(R)$ and $\Sym^3V$ with $S_3(R)$.
For a polynomial $F\in R[x]$ and elements $y_1,\dots,y_e$ of a commutative $R$-algebra, $F(y)$ denotes the value of $F$ at $x_i=y_i$.
The leading form of a polynomial of degree two is its homogeneous part of degree two.
A prime field is $\Q$ or $\F_p$ for a prime number $p$.
We say that a ring homomorphism $U\to P$ is additively pure if it is injective and pure as an inclusion of abelian groups.
The multiplication rate of a finite free algebra over $R$ is at most $n$ if $\tR_R(M^{(m)})\le n$ for the multiplication tensor $M^{(m)}$ of every fixed order $m\ge3$.
A property holds for general points of an irreducible variety if it holds on a nonempty open subset.

\subsubsection{Charts of laws}\label{sec:app:PC1:laws}

A structural law with onto quadratic product is determined, up to its top corrections, by its quadratic relations and its cubic map.
We want to write all such laws as specializations of universal laws whose coefficient rings are localizations of polynomial rings over $\Z$.
For this we normalize a basis of the relations at $c$ chosen monomials of degree two, and we solve the conditions that the relations impose on the cubic map at $ce$ chosen monomials of degree three.
The chosen monomials are called pivots.
Different laws need different pivots, and each choice of pivots gives one chart.

\begin{definition}\label{app:PC1:def1}
A pivot choice is a pair $(\mathcal P,\mathcal C)$ in which $\mathcal P=\{p_1,\dots,p_c\}$ is an ordered set of $c$ monomials of degree two and $\mathcal C$ is a set of $ce$ monomials of degree three.
We write $\mathcal N_2$ for the set of the $h$ monomials of degree two outside $\mathcal P$, and $\mathcal N_3$ for the set of the $\nu$ monomials of degree three outside $\mathcal C$.
We put
\[
\mathcal M_2=\{1,x_1,\dots,x_e\}\cup\mathcal N_2,\qquad \mathcal M_3=\mathcal M_2\cup\mathcal N_3 ,
\]
which are sets of $n_0$ and of $n_0+\nu$ monomials.
Let $F=(F_1,\dots,F_c)$ be forms in $S_2(R)$ over a ring $R$.
The pivot minor $\pi_{\mathcal P}(F)$ is the determinant of the $c\times c$ matrix of the coefficients of the $F_a$ at the monomials $p_b$.
The consequence minor $\Delta_{\mathcal C}(F)$ is the determinant of the square matrix of size $ce$ formed by the coefficients of the cubic forms $x_iF_a$ at the monomials of $\mathcal C$, the rows and the columns being taken in a fixed order.
\end{definition}

If $F'=\gamma F$ for an invertible $c\times c$ matrix $\gamma$ over $R$, then
\begin{equation}\label{eq:PC1:minors}
\pi_{\mathcal P}(F')=\det(\gamma)\,\pi_{\mathcal P}(F),\qquad \Delta_{\mathcal C}(F')=\det(\gamma)^{e}\,\Delta_{\mathcal C}(F),
\end{equation}
because the forms $x_iF'_a$ are obtained from the forms $x_iF_a$ by the matrix $\gamma$ repeated $e$ times.
So whether the two minors are units depends only on the module spanned by the $F_a$.

\begin{definition}\label{app:PC1:def2}
Let a structural law of type $(1,e,h,g)$ over a ring $R$ be given together with a basis $x_1,\dots,x_e$ of $V$.
We say that the law lies in the chart $(\mathcal P,\mathcal C)$ if $\beta$ is onto, its kernel is a free $R$-module, and for a basis $F_1,\dots,F_c$ of the kernel the elements $\pi_{\mathcal P}(F)$ and $\Delta_{\mathcal C}(F)$ are units of $R$.
\end{definition}

Suppose the law lies in the chart $(\mathcal P,\mathcal C)$.
Multiplying a basis of $\ker\beta$ by the inverse of its matrix of coefficients at $\mathcal P$, we get the unique basis of the form
\[
Q_a=p_a+\sum_{m\in\mathcal N_2}q_{a,m}\,m\qquad(1\le a\le c),
\]
which we call the basis normalized at $\mathcal P$.
The cubic forms $x_iQ_a$ together with the monomials of $\mathcal N_3$ form a basis of $S_3(R)$.
Indeed, the matrix that expresses them in the basis of monomials, ordered with $\mathcal C$ first, is block triangular, and its diagonal blocks are the matrix of the consequence minor and an identity matrix.
In particular the $ce$ forms $x_iQ_a$ stay linearly independent over every residue field of $R$, so that a law which lies in a chart satisfies the condition of independent consequences.
The property of lying in a chart is preserved by every base change $R\to R'$, since $\beta$ is a split surjection and its kernel is carried to the kernel of the base change of $\beta$.
Finally, the kernel of $\beta$ can be described without reference to $W$: a form $F\in S_2(R)$ lies in $\ker\beta$ if and only if the element $F(x)$ of the algebra lies in $L$, because the component of $F(x)$ in $W$ is $\beta(F)$.

We now define the universal laws.
Fix a pivot choice $(\mathcal P,\mathcal C)$.
Let $q_{a,m}$, for $1\le a\le c$ and $m\in\mathcal N_2$, let $\varphi_{s,m}$, for $1\le s\le g$ and $m\in\mathcal N_3$, and let $\tau_{a,s}$, for $1\le a\le c$ and $1\le s\le g$, be independent variables.
Put $Q_a=p_a+\sum_{m\in\mathcal N_2}q_{a,m}m$, a form with coefficients in $\Z[q]$, and $\Delta=\Delta_{\mathcal C}(Q)\in\Z[q]$.
Let
\[
U_{\mathcal P,\mathcal C}=\Z[q,\varphi][\Delta^{-1}],\qquad U^{\mathrm{top}}_{\mathcal P,\mathcal C}=U_{\mathcal P,\mathcal C}[\tau].
\]
These rings are zero if $\Delta=0$; in that case we say that the chart is empty.
Otherwise they are domains, localizations of polynomial rings over $\Z$.
Over $U_{\mathcal P,\mathcal C}$ the forms $x_iQ_a$ and the monomials of $\mathcal N_3$ form a basis of $S_3$, as we have seen.
So there is a unique linear map
\[
\Phi=(\Phi_1,\dots,\Phi_g)\colon S_3(U_{\mathcal P,\mathcal C})\longrightarrow U_{\mathcal P,\mathcal C}^{\,g},\qquad \Phi_s(m)=\varphi_{s,m}\ \ (m\in\mathcal N_3),\qquad \Phi(x_iQ_a)=0 .
\]

\begin{definition}\label{app:PC1:def3}
The universal law of the chart $(\mathcal P,\mathcal C)$ is the following algebra over $U^{\mathrm{top}}_{\mathcal P,\mathcal C}$.
It is free with basis
\[
1,\qquad x_i\ (1\le i\le e),\qquad w_m\ (m\in\mathcal N_2),\qquad l_s\ (1\le s\le g),
\]
and $V$, $W$, $L$ are spanned by the $x_i$, the $w_m$ and the $l_s$.
Let $\beta\colon S_2\to W$ be the linear map with $\beta(m)=w_m$ for $m\in\mathcal N_2$ and $\beta(p_a)=-\sum_{m\in\mathcal N_2}q_{a,m}w_m$.
The products are
\[
x_ix_j=\begin{cases}\beta(x_ix_j)&\text{if }x_ix_j\in\mathcal N_2,\\[2pt] \beta(p_a)+\sum_{s}\tau_{a,s}\,l_s&\text{if }x_ix_j=p_a,\end{cases}
\qquad
x_iw_m=\sum_{s=1}^{g}\Phi_s(x_im)\,l_s ,
\]
the element $1$ is the unit, and all other products of two basis elements different from $1$ are zero.
The universal graded law of the chart is the algebra over $U_{\mathcal P,\mathcal C}$ defined by the same formulas with all $\tau_{a,s}$ replaced by zero.
\end{definition}

\begin{lemma}\label{app:PC1:lem1}
The universal law of the chart $(\mathcal P,\mathcal C)$ is a structural law of type $(1,e,h,g)$ over $U^{\mathrm{top}}_{\mathcal P,\mathcal C}$.
With the basis $x_1,\dots,x_e$ of $V$ it lies in the chart $(\mathcal P,\mathcal C)$.
The basis of $\ker\beta$ normalized at $\mathcal P$ is $Q_1,\dots,Q_c$, the cubic map of the law is $\Phi$, and
\[
m(x)=\sum_{s}\Phi_s(m)\,l_s\quad\text{for every cubic monomial }m,\qquad Q_a(x)=\sum_{s}\tau_{a,s}\,l_s .
\]
The same holds for the universal graded law, with $\tau=0$.
\end{lemma}

\begin{proof}
The map $\beta$ is onto.
A form $\sum_{m\in\mathcal N_2}c_mm+\sum_ad_ap_a$ is mapped to $\sum_m(c_m-\sum_ad_aq_{a,m})w_m$, which is zero if and only if the form equals $\sum_ad_aQ_a$.
So $\ker\beta$ is free with basis $Q_1,\dots,Q_c$, for which $\pi_{\mathcal P}(Q)=1$ and $\Delta_{\mathcal C}(Q)=\Delta$ is a unit.

The pairing is $\mu(w_m)(x_k)=\Phi(x_km)$.
We compute the cubic array $\mu(\beta(x_ix_j))(x_k)$.
If $x_ix_j\in\mathcal N_2$ it is $\Phi(x_ix_jx_k)$.
If $x_ix_j=p_a$ it is
\[
-\sum_{m}q_{a,m}\Phi(x_km)=\Phi\bigl(x_k(p_a-Q_a)\bigr)=\Phi(x_kp_a),
\]
because $\Phi(x_kQ_a)=0$.
In both cases the value is $\Phi(x_ix_jx_k)$, which is symmetric in $i,j,k$.
As recalled in \cref{sec:src:15.1}, a quadratic product, a pairing with symmetric cubic array, and arbitrary top corrections define a structural law.
The computation also shows that the cubic map is $\Phi$.
The product $x_ix_jx_k$ in the algebra equals $\mu(\beta(x_ix_j))(x_k)$, since $x_k$ annihilates $L$, and this gives the formula for $m(x)$.
Finally $Q_a(x)=p_a(x)+\sum_mq_{a,m}m(x)$ has component $\beta(Q_a)=0$ in $W$ and component $\sum_s\tau_{a,s}l_s$ in $L$.
\end{proof}

The next lemma says that the universal law deserves its name.
We formulate it with a uniqueness statement, which will let us compare different charts and different constructions of the same law.

\begin{lemma}\label{app:PC1:lem2}
Let $R$ be a ring.
Let a structural law of type $(1,e,h,g)$ over $R$ be given with a basis $x_1,\dots,x_e$ of $V$ and a basis $l_1,\dots,l_g$ of $L$, and suppose that it lies in the chart $(\mathcal P,\mathcal C)$.
Then there is exactly one ring homomorphism $\lambda\colon U^{\mathrm{top}}_{\mathcal P,\mathcal C}\to R$ such that the base change of the universal law along $\lambda$ is isomorphic to the given law by an isomorphism of $R$-algebras that maps each $x_i$ to $x_i$ and each $l_s$ to $l_s$.
It is given by the following rules, in which products are computed in the given algebra:
\begin{enumerate}[label=(\roman*)]
\item the forms $p_a+\sum_m\lambda(q_{a,m})m$ are the basis of $\ker\beta$ normalized at $\mathcal P$;
\item $m(x)=\sum_s\lambda(\varphi_{s,m})\,l_s$ for $m\in\mathcal N_3$;
\item $Q_a(x)=\sum_s\lambda(\tau_{a,s})\,l_s$ for the forms $Q_a$ of (i).
\end{enumerate}
If $VV\subseteq W$ in the given law, then $\lambda(\tau_{a,s})=0$ for all $a$ and $s$.
\end{lemma}

We call $\lambda$ the classifying homomorphism of the law with its two bases.
When all $\lambda(\tau_{a,s})$ vanish we regard $\lambda$ as a homomorphism from $U_{\mathcal P,\mathcal C}$, and the given law is then a base change of the universal graded law.

\begin{proof}
A product of three elements of $V$ lies in $L$, and $Q_a(x)$ lies in $L$ because its component in $W$ is $\beta(Q_a)=0$.
So the rules (i) to (iii) define values $\lambda(q_{a,m})$, $\lambda(\varphi_{s,m})$, $\lambda(\tau_{a,s})$ in $R$.
The image of $\Delta$ is the consequence minor of the normalized basis, a unit.
Hence the rules define a homomorphism $\lambda$.

Put $w_m=m(x)$ for $m\in\mathcal N_2$.
The component of $w_m$ in $W$ is $\beta(m)$.
The elements $\beta(m)$ with $m\in\mathcal N_2$ generate $W$, because $\beta$ is onto and $\beta(p_a)=-\sum_m\lambda(q_{a,m})\beta(m)$.
They are $h$ generators of a free module of rank $h$, so they form a basis of $W$.
Since each $w_m$ differs from $\beta(m)$ by an element of $L$, the elements $1$, $x_i$, $w_m$, $l_s$ form a basis of the algebra.
We compute the products in this basis.
If $x_ix_j\in\mathcal N_2$, then $x_ix_j=w_{x_ix_j}$.
If $x_ix_j=p_a$, then
\[
x_ix_j=Q_a(x)-\sum_m\lambda(q_{a,m})\,m(x)=-\sum_m\lambda(q_{a,m})\,w_m+\sum_s\lambda(\tau_{a,s})\,l_s .
\]
The map $S_3(R)\to L$, $F\mapsto F(x)$, is linear.
It vanishes on the forms $x_iQ_a$, because $Q_a(x)\in L$ and $V$ annihilates $L$.
On the monomials of $\mathcal N_3$ it agrees, by (ii), with the base change $\Phi^\lambda$ of $\Phi$ along $\lambda$, and $\Phi^\lambda$ vanishes on the forms $x_iQ_a$ as well.
These forms and the monomials of $\mathcal N_3$ are a basis of $S_3(R)$.
Hence $F(x)=\sum_s\Phi^\lambda_s(F)\,l_s$ for every cubic form $F$, and in particular $x_iw_m=\sum_s\Phi^\lambda_s(x_im)\,l_s$.
A product $w_mw_{m'}$ is a product of four elements of $V$ and is zero, and the $l_s$ annihilate $V\oplus W\oplus L$.
So the structure constants in the basis $1$, $x_i$, $w_m$, $l_s$ are those of the universal law at $\lambda$, which gives the isomorphism.

For the uniqueness, let $\lambda'$ be a homomorphism with the stated property.
By \cref{app:PC1:lem1} the rules (i) to (iii) hold for the universal law itself with the identity in place of $\lambda$, hence for its base change along $\lambda'$ with $\lambda'$ in place of $\lambda$.
The three rules are stated in terms of the algebra, the elements $x_i$ and $l_s$, and the submodule $L$ spanned by the $l_s$; recall that $\ker\beta$ consists of the forms $F$ with $F(x)\in L$.
An isomorphism of algebras that respects the $x_i$ and the $l_s$ therefore carries the rules for one law to the rules for the other, and $\lambda'=\lambda$.
If $VV\subseteq W$, then $Q_a(x)\in W\cap L=0$.
\end{proof}

Over a local ring every law of the kind considered in \cref{app:PC1:charts,app:PC1:extra} lies in a chart.

\begin{lemma}\label{app:PC1:lem3}
Let $R$ be a local ring, and let a structural law of type $(1,e,h,g)$ over $R$ have onto quadratic product and satisfy the condition of independent consequences.
For every basis $x_1,\dots,x_e$ of $V$ there is a pivot choice $(\mathcal P,\mathcal C)$ such that the law lies in the chart $(\mathcal P,\mathcal C)$.
\end{lemma}

\begin{proof}
The map $\beta\colon S_2(R)\to W$ is onto a free module, so it has a section, and $\ker\beta$ is a direct summand of $S_2(R)$.
It is projective of rank $c$, hence free, since $R$ is local.
Let $F_1,\dots,F_c$ be a basis and let $\kappa$ be the residue field of $R$.
The images of the $F_a$ in $S_2(\kappa)$ are linearly independent, because $\ker\beta$ is a direct summand.
So some $c\times c$ minor of their matrix of coefficients is nonzero in $\kappa$, that is, a unit of $R$; this gives $\mathcal P$.
The kernel of $\beta\otimes\kappa$ is spanned by the images of the $F_a$, and by the condition of independent consequences the $ce$ forms $x_iF_a$ are linearly independent in $S_3(\kappa)$.
So some minor of size $ce$ of their matrix of coefficients is a unit of $R$; this gives $\mathcal C$.
\end{proof}

Two charts of the same type overlap, and on the overlap their universal laws agree.
We make this precise in a form that will be used three times: to move a witness from one chart to another, to remove the top corrections, and to pass to a normalized cubic map.

\begin{lemma}\label{app:PC1:lem4}
Let $(\mathcal P,\mathcal C)$ and $(\mathcal P',\mathcal C')$ be pivot choices.
Let $Q$ and $Q'$ be the universal forms of the two charts, and put
\[
\delta=\pi_{\mathcal P'}(Q)\,\Delta_{\mathcal C'}(Q)\in U_{\mathcal P,\mathcal C},\qquad
\delta'=\pi_{\mathcal P}(Q')\,\Delta_{\mathcal C}(Q')\in U_{\mathcal P',\mathcal C'} .
\]
\begin{enumerate}[label=(\roman*)]
\item Over $U^{\mathrm{top}}_{\mathcal P,\mathcal C}[\delta^{-1}]$ the universal law of $(\mathcal P,\mathcal C)$ lies in the chart $(\mathcal P',\mathcal C')$.
Its classifying homomorphism
\[
\iota\colon U^{\mathrm{top}}_{\mathcal P',\mathcal C'}\longrightarrow U^{\mathrm{top}}_{\mathcal P,\mathcal C}[\delta^{-1}]
\]
maps $\delta'$ to a unit and induces an isomorphism $U^{\mathrm{top}}_{\mathcal P',\mathcal C'}[\delta'^{-1}]\to U^{\mathrm{top}}_{\mathcal P,\mathcal C}[\delta^{-1}]$.
It maps $U_{\mathcal P',\mathcal C'}$ into $U_{\mathcal P,\mathcal C}[\delta^{-1}]$, and it induces an isomorphism $U_{\mathcal P',\mathcal C'}[\delta'^{-1}]\to U_{\mathcal P,\mathcal C}[\delta^{-1}]$.
There is an invertible matrix $\gamma$ over $U_{\mathcal P,\mathcal C}[\delta^{-1}]$ such that
\[
\iota(Q'_b)=\sum_a\gamma_{ba}Q_a,\qquad \iota(\Phi')=\Phi,\qquad \iota(\tau'_{b,s})=\sum_a\gamma_{ba}\tau_{a,s} .
\]
\item Let $k$ be a field over which both charts are not empty, that is, $U_{\mathcal P,\mathcal C}\otimes k\ne0$ and $U_{\mathcal P',\mathcal C'}\otimes k\ne0$.
Then $\delta\ne0$ in the domain $U_{\mathcal P,\mathcal C}\otimes k$.
\end{enumerate}
\end{lemma}

\begin{proof}
(i) Over $U^{\mathrm{top}}_{\mathcal P,\mathcal C}[\delta^{-1}]$ the kernel of $\beta$ is free on $Q_1,\dots,Q_c$, by \cref{app:PC1:lem1}, and the minors $\pi_{\mathcal P'}(Q)$ and $\Delta_{\mathcal C'}(Q)$ are units.
So the law lies in the chart $(\mathcal P',\mathcal C')$, and \cref{app:PC1:lem2} gives $\iota$.
Let $\gamma$ be the inverse of the matrix of the coefficients of the $Q_a$ at $\mathcal P'$.
The basis of $\ker\beta$ normalized at $\mathcal P'$ is $\gamma Q$, so rule (i) of \cref{app:PC1:lem2} gives $\iota(Q'_b)=\sum_a\gamma_{ba}Q_a$.
Rule (iii) gives $\sum_s\iota(\tau'_{b,s})l_s=\sum_a\gamma_{ba}Q_a(x)=\sum_a\gamma_{ba}\sum_s\tau_{a,s}l_s$.
By rule (ii) and \cref{app:PC1:lem1}, $\iota(\varphi'_{s,m})=\Phi_s(m)$ for $m\in\mathcal N'_3$.
The maps $\iota(\Phi')$ and $\Phi$ both vanish on the forms $x_i\iota(Q'_b)$, which span the same module as the forms $x_iQ_a$, and they agree on $\mathcal N'_3$; hence $\iota(\Phi')=\Phi$.
These formulas show that $\iota$ maps the variables $q'$ and $\varphi'$ into $U_{\mathcal P,\mathcal C}[\delta^{-1}]$.
By \eqref{eq:PC1:minors}, $\iota(\delta')=\det(\gamma)^{1+e}\,\Delta$, which is a unit.

Exchanging the two charts, we get a homomorphism $\iota'\colon U^{\mathrm{top}}_{\mathcal P,\mathcal C}\to U^{\mathrm{top}}_{\mathcal P',\mathcal C'}[\delta'^{-1}]$ that maps $\delta$ to a unit.
Consider the composite of $\iota'$ with the extension of $\iota$ to $U^{\mathrm{top}}_{\mathcal P',\mathcal C'}[\delta'^{-1}]$.
By the defining property of $\iota'$ and of $\iota$, the base change of the universal law of $(\mathcal P,\mathcal C)$ along this composite is isomorphic, with the $x_i$ and the $l_s$ respected, to the universal law of $(\mathcal P,\mathcal C)$ over $U^{\mathrm{top}}_{\mathcal P,\mathcal C}[\delta^{-1}]$.
The uniqueness in \cref{app:PC1:lem2} shows that the composite is the localization map.
The same holds with the two charts exchanged.
So the extensions of $\iota$ and $\iota'$ to the localized rings are inverse isomorphisms.
The same argument with the universal graded laws gives the isomorphism between $U_{\mathcal P',\mathcal C'}[\delta'^{-1}]$ and $U_{\mathcal P,\mathcal C}[\delta^{-1}]$.

(ii) We may replace $k$ by an algebraic closure, since a nonzero element stays nonzero.
Consider the affine space $S_2(k)^c$ of all $c$-tuples of quadratic forms.
The polynomial function $\pi_{\mathcal P}\Delta_{\mathcal C}$ on it is not zero: by hypothesis $\Delta\ne0$ in $k[q]$, so $\Delta(q^0)\ne0$ for some point $q^0$ with coordinates in $k$, and the tuple $Q(q^0)$ has pivot minor one.
In the same way $\pi_{\mathcal P'}\Delta_{\mathcal C'}$ is not zero.
The product of the two functions is then not zero, and since $k$ is infinite there is a tuple $F$ at which all four minors are nonzero.
Normalize it at $\mathcal P$.
By \eqref{eq:PC1:minors} the four minors of the normalized tuple are still nonzero.
The normalized tuple is $Q(q^1)$ for a point $q^1$, and $\delta$ does not vanish at the points of $\Spec(U_{\mathcal P,\mathcal C}\otimes k)$ above $q^1$.
\end{proof}

The descent arguments below pass through localizations of the chart rings.
The next lemma gives the purity of such a localization.

\begin{lemma}\label{app:PC1:lem5}
Let $U$ be a polynomial ring in finitely many variables over $U_{\mathcal P,\mathcal C}$, and let $d\in U$.
Suppose that for every prime number $p$ with $U/pU\ne0$ the image of $d$ in $U/pU$ is not zero.
Then the homomorphism $U\to U[d^{-1}]$ is additively pure.
\end{lemma}

\begin{proof}
If $U=0$ there is nothing to prove.
Otherwise $U$ is a localization of a polynomial ring over $\Z$ at the nonzero polynomial $\Delta$.
It is a domain without torsion, and so is $U[d^{-1}]$, provided $d\ne0$.
For every prime $p$ the ring $U/pU$ is the localization at $\Delta$ of a polynomial ring over $\F_p$, so it is a domain or zero.
It is not zero for the primes that do not divide all coefficients of $\Delta$.
For such a prime $d$ is nonzero modulo $p$, so $d\ne0$, and $U\to U[d^{-1}]$ is injective.
For every prime $p$ the map $U/pU\to U[d^{-1}]/pU[d^{-1}]$ is the localization of $U/pU$ at $d$.
It is injective, because $U/pU$ is zero, or a domain in which $d\ne0$.
\Cref{src:14.8:lem1} gives the purity.
\end{proof}

We shall also need to know that a law is smoothable when it is the fiber at $t=0$ of a family that is split for invertible $t$.
The following form of this fact needs only an injective map of coefficient rings, and it applies to families over rings of formal power series as well.

\begin{lemma}\label{app:PC1:lem6}
Let $k$ be an algebraically closed field and let $U_k$ be a $k$-algebra.
Let $\mathfrak C$ be a commutative associative unital algebra over $U_k$ that is free of rank $n$ with a basis whose first element is the unit.
Suppose there are an injective homomorphism of $k$-algebras $U_k\to B$ and an algebra $\mathfrak A$ over $B[t]$, or over $B[[t]]$, with the following properties:
\begin{enumerate}[label=(\roman*)]
\item $\mathfrak A$ is free of rank $n$ with a basis whose first element is the unit, and its structure constants at $t=0$ in this basis are the images in $B$ of the structure constants of $\mathfrak C$;
\item after $t$ is inverted, $\mathfrak A$ is isomorphic to the split algebra of rank $n$ over $B[t,t^{-1}]$, respectively over $B((t))$.
\end{enumerate}
Then for every homomorphism of $k$-algebras $U_k\to k$ the base change of $\mathfrak C$ is a smoothable algebra.
\end{lemma}

\begin{proof}
Let $G$ be a polynomial with coefficients in $k$, in the structure constants of laws of rank $n$, that vanishes on all split laws over $k$.
We claim that $G$ vanishes on the structure constants of every algebra over a $k$-algebra $R$ that is isomorphic to $R^n$ and has a basis whose first element is the unit.
Such a basis is given by an invertible $n\times n$ matrix over $R$ whose first column has all entries equal to one, the columns being the basis vectors.
The structure constants are polynomials with integer coefficients in the entries of the matrix and in the inverse of its determinant.
So $G$ becomes a regular function on the variety of these matrices over $k$, which is an open subset of an affine space.
This function vanishes at all points with coordinates in $k$, which are dense, hence it is zero, and the claim follows.

Apply the claim to $\mathfrak A$ with $t$ inverted.
The value of $G$ at the structure constants of $\mathfrak A$ is an element of $B[t]$, respectively of $B[[t]]$, that becomes zero when $t$ is inverted.
Since $t$ is not a zero divisor, this element is zero, and so is its value at $t=0$.
By (i) this value is the image in $B$ of the value of $G$ at the structure constants of $\mathfrak C$, an element of $U_k$.
Since $U_k\to B$ is injective, $G$ vanishes on the structure constants of $\mathfrak C$, and therefore on those of every base change of $\mathfrak C$ to $k$.
The Zariski closure of the split laws in $\mathcal H_n(k)$ is the set of common zeros of all such $G$.
So every base change of $\mathfrak C$ to $k$ is smoothable in the sense of \cref{src:4.1:def1}.
\end{proof}

We can now reduce the two theorems to statements about universal laws.

\begin{proposition}\label{app:PC1:prop1}
Fix $e$, $c$ and $g$.
\begin{enumerate}[label=(\roman*)]
\item Suppose that for every pivot choice $(\mathcal P,\mathcal C)$ the universal law of the chart has multiplication rate at most $n$ over $U^{\mathrm{top}}_{\mathcal P,\mathcal C}$.
Then every structural law of type $(1,e,h,g)$ with onto quadratic product and independent consequences, over any nonzero commutative ring $A$, has optimal multiplication rate over $A$.
\item Suppose that for every pivot choice $(\mathcal P,\mathcal C)$, every algebraically closed field $k$ and every homomorphism $U^{\mathrm{top}}_{\mathcal P,\mathcal C}\to k$, the base change of the universal law to $k$ is smoothable.
Then every structural law of type $(1,e,h,g)$ over a field with onto quadratic product and independent consequences is geometrically smoothable.
\end{enumerate}
\end{proposition}

\begin{proof}
(i) The lower bound is \eqref{eq:src:4.1}.
For the upper bound, \cref{src:3.1} shows that it suffices to bound the rate over the local rings $A_{\mathfrak m}$ at the maximal ideals of $A$.
The base change of the law to $A_{\mathfrak m}$ is a structural law with onto quadratic product.
It satisfies the condition of independent consequences, because the residue fields of $A_{\mathfrak m}$ are residue fields of $A$ and the kernel of $\beta$ is compatible with base change.
Choose bases of $V$ and of $L$.
By \cref{app:PC1:lem3} the law lies in a chart, and by \cref{app:PC1:lem2} it is isomorphic to a base change of the universal law of that chart.
The entries of a multiplication tensor of a base change are the images of the entries of the tensor of the universal law, and base change does not increase the asymptotic rank.
So the rate over $A_{\mathfrak m}$ is at most $n$.

(ii) Let the law be given over a field $F$ and let $k$ be an algebraic closure of $F$.
The base change to $k$ is a structural law with onto quadratic product, and the multiplication map $V\otimes\ker\beta\to S_3$ stays injective under the field extension.
By \cref{app:PC1:lem3,app:PC1:lem2}, applied over the local ring $k$, the base change is isomorphic to a base change of a universal law along a homomorphism to $k$.
\end{proof}

\subsubsection{Weighted points and descent from a witness}\label{sec:app:PC1:points}

We describe the construction with weighted points over an arbitrary ring, and then the ring $P$ over which the construction is universal.
The main result of this part is \cref{app:PC1:prop2}: if there is a witness in every characteristic, then the universal graded law of every chart has multiplication rate $n$.

\begin{definition}\label{app:PC1:def4}
Let $B$ be a nonzero ring and $(\mathcal P,\mathcal C)$ a pivot choice.
A configuration over $B$ for the chart $(\mathcal P,\mathcal C)$ consists of the following data:
\begin{enumerate}[label=(\roman*)]
\item forms $Q_a=p_a+\sum_{m\in\mathcal N_2}q_{a,m}m\in S_2(B)$, for $1\le a\le c$, whose consequence minor $\Delta_{\mathcal C}(Q)$ is a unit, and polynomials $D_a\in B[x]$ of degree at most one;
\item points $\xi_1,\dots,\xi_n\in B^e$ that lie on the $c$ quadrics, that is, $(Q_a+D_a)(\xi_v)=0$ for all $a$ and $v$;
\item an invertible $g\times g$ matrix $\Omega$ over $B$.
\end{enumerate}
It is required that the square matrix $\bigl(m(\xi_v)\bigr)$, with rows indexed by $v\le n_0$ and columns by $m\in\mathcal M_2$, be invertible.
\end{definition}

The points $\xi_1,\dots,\xi_{n_0}$ are the base points, and $b_s=\xi_{n_0+s}$, for $1\le s\le g$, are the extra points.
The index $v$ of a point is called its label; two labels may carry the same point.
For a polynomial $f\in B[x]$ we write
\[
\operatorname{ev}(f)=\bigl(f(\xi_1),\dots,f(\xi_n)\bigr)\in B^n .
\]
This is a homomorphism of rings from $B[x]$ to the split algebra $B^n$.
By the last requirement of the definition there are unique polynomials $\Lambda_v$ in the span of $\mathcal M_2$, for $v\le n_0$, with $\Lambda_v(\xi_{v'})=\delta_{vv'}$ for $v'\le n_0$.
They are the Lagrange polynomials of the base points.
Every polynomial $f$ in the span of $\mathcal M_2$ satisfies $f=\sum_{v\le n_0}f(\xi_v)\Lambda_v$, because the difference lies in the span of $\mathcal M_2$ and vanishes at the base points.

The weights of the configuration are the vectors $\omega_1,\dots,\omega_n\in B^g$ defined as follows.
The weight $\omega_{n_0+s}$ of the extra point $b_s$ is the $s$th row $\Omega_s$ of $\Omega$, and
\begin{equation}\label{eq:PC1:weights}
\omega_v=-\sum_{s=1}^{g}\Lambda_v(b_s)\,\Omega_s\qquad(v\le n_0).
\end{equation}
The moment of a vector $u\in B^n$ is $\omega(u)=\sum_{v=1}^nu_v\,\omega_v\in B^g$, and the moment of a polynomial $f$ is $\omega(\operatorname{ev}(f))$.
Let $\mathbf e_1,\dots,\mathbf e_g$ be the standard basis of $B^g$.
Finally let $\chi_s\in B^n$ be the vector whose coordinate at the label $n_0+s'$ is the entry $(\Omega^{-1})_{ss'}$ and whose coordinates at the base labels are zero.
Then $\omega(\chi_s)=\sum_{s'}(\Omega^{-1})_{ss'}\Omega_{s'}=\mathbf e_s$.

The next lemma is the degeneration.
It is the analogue of Steps~2 and~3 of the proof of \cref{src:15.1}, with the moments in the part of the coefficients of the forms.

\begin{lemma}\label{app:PC1:lem7}
Let $(Q,D,\xi,\Omega)$ be a configuration over $B$ for the chart $(\mathcal P,\mathcal C)$.
\begin{enumerate}[label=(\roman*)]
\item The moment of every polynomial of degree at most two is zero.
\item The vectors $\operatorname{ev}(m)$, for $m\in\mathcal M_2$, and $\chi_1,\dots,\chi_g$ form a basis of $B^n$.
In the expansion of a vector $u\in B^n$ in this basis, the coefficient of $\chi_s$ is the $s$th coordinate of $\omega(u)$.
\item Let $\mathfrak A$ be the $B[t]$-submodule of $B[t]^n$ spanned by the vectors $t^{\deg m}\operatorname{ev}(m)$, for $m\in\mathcal M_2$, and $t^3\chi_s$.
It is free on these vectors and it is a $B[t]$-subalgebra of $B[t]^n$.
It contains $t^{2}\operatorname{ev}(p_a)$ for every pivot $p_a$, and $\mathfrak A[t^{-1}]=B[t,t^{-1}]^n$.
\item Let $x_i$, $w_m$ and $l_s$ be the classes in $\mathfrak A/t\mathfrak A$ of $t\operatorname{ev}(x_i)$, of $t^2\operatorname{ev}(m)$ for $m\in\mathcal N_2$, and of $t^3\chi_s$, and let $V$, $W$, $L$ be their spans.
Then $\mathfrak A/t\mathfrak A$ is a structural law of type $(1,e,h,g)$ over $B$ with $VV\subseteq W$, and it lies in the chart $(\mathcal P,\mathcal C)$.
Its classifying homomorphism $U_{\mathcal P,\mathcal C}\to B$, for the bases $x_i$ and $l_s$, maps
\[
q_{a,m}\longmapsto q_{a,m},\qquad \varphi_{s,m}\longmapsto\omega\bigl(\operatorname{ev}(m)\bigr)_s\quad(m\in\mathcal N_3).
\]
\item The multiplication rate of $\mathfrak A/t\mathfrak A$ over $B$ is at most $n$.
\end{enumerate}
\end{lemma}

\begin{proof}
(i) For $m\in\mathcal M_2$ we have $\sum_{v\le n_0}m(\xi_v)\Lambda_v=m$, hence by \eqref{eq:PC1:weights}
\[
\omega(\operatorname{ev}(m))=-\sum_s\Bigl(\sum_{v\le n_0}m(\xi_v)\Lambda_v(b_s)\Bigr)\Omega_s+\sum_sm(b_s)\Omega_s=0 .
\]
A pivot $p_a$ satisfies $\operatorname{ev}(p_a)=-\sum_{m\in\mathcal N_2}q_{a,m}\operatorname{ev}(m)-\operatorname{ev}(D_a)$, because the points lie on the quadrics.
The right side is a combination of the vectors $\operatorname{ev}(m)$ with $m\in\mathcal M_2$, so its moment is zero.

(ii) Order the labels with the base labels first.
The matrix whose columns are the vectors $\operatorname{ev}(m)$, $m\in\mathcal M_2$, followed by the $\chi_s$ is block triangular.
Its diagonal blocks are the matrix $(m(\xi_v))_{v\le n_0}$ and $\Omega^{-1}$, which are invertible.
If $u=\sum_mc_m\operatorname{ev}(m)+\sum_sd_s\chi_s$, then $\omega(u)=\sum_sd_s\mathbf e_s$ by (i).

(iii) Write $X_m=t^{\deg m}\operatorname{ev}(m)$ for $m\in\mathcal M_2$ and $Y_s=t^3\chi_s$.
By (ii) these vectors are linearly independent over $B[t]$, and they form a basis of $B[t,t^{-1}]^n$ over $B[t,t^{-1}]$.
The vector $X_1=\operatorname{ev}(1)$ is the unit.
We show that the product of two of the other generators lies in $\mathfrak A$, and we compute its class modulo $t\mathfrak A$.

Firstly, $X_{x_i}X_{x_j}=t^2\operatorname{ev}(x_ix_j)$.
If $x_ix_j\in\mathcal N_2$ this is $X_{x_ix_j}$.
If $x_ix_j=p_a$, write $D_a=d_0+\sum_kd_kx_k$; then
\[
t^2\operatorname{ev}(p_a)=-\sum_{m\in\mathcal N_2}q_{a,m}X_m-t\sum_kd_kX_{x_k}-t^2d_0X_1 ,
\]
which lies in $\mathfrak A$ and is congruent to $-\sum_mq_{a,m}X_m$ modulo $t\mathfrak A$.

Secondly, for $m\in\mathcal N_2$ we have $X_{x_i}X_m=t^3\operatorname{ev}(x_im)$.
By (ii),
\[
\operatorname{ev}(x_im)=\sum_{m'\in\mathcal M_2}c_{m'}\operatorname{ev}(m')+\sum_s\omega(\operatorname{ev}(x_im))_s\,\chi_s
\]
with coefficients $c_{m'}\in B$, so that
\[
X_{x_i}X_m=\sum_{m'\in\mathcal M_2}c_{m'}\,t^{3-\deg m'}X_{m'}+\sum_s\omega(\operatorname{ev}(x_im))_s\,Y_s .
\]
This lies in $\mathfrak A$ and is congruent to $\sum_s\omega(\operatorname{ev}(x_im))_sY_s$ modulo $t\mathfrak A$.

Thirdly, a product of two generators of the form $X_m$ with $m\in\mathcal N_2$ is $t^4$ times a vector of $B^n$.
A product of $Y_s$ with a generator $X_m$, $\deg m\ge1$, or with $Y_{s'}$, is $t^{3+d}$ times a vector of $B^n$, where $d\ge1$ is the degree of the second generator, with $d=3$ for $Y_{s'}$.
Expanding the vector of $B^n$ by (ii), and using that the generators carry powers of $t$ of exponent at most three, we see that each of these products lies in $t\mathfrak A$.

So $\mathfrak A$ is a subalgebra, and after $t$ is inverted its generators form a basis of $B[t,t^{-1}]^n$.

(iv) By (iii) the algebra $\mathfrak A/t\mathfrak A$ is free over $B$ on $1$, the $x_i$, the $w_m$ and the $l_s$, and its products are as follows.
The product $x_ix_j$ is $w_{x_ix_j}$ if $x_ix_j\in\mathcal N_2$, and $-\sum_mq_{a,m}w_m$ if $x_ix_j=p_a$.
The product $x_iw_m$ is $\sum_s\omega(\operatorname{ev}(x_im))_sl_s$.
All products of two elements of $W\oplus L$, and of an element of $L$ with an element of $V$, are zero.
Hence $VV\subseteq W$, $VW\subseteq L$, $W^2=0$ and $L(V\oplus W\oplus L)=0$.
The algebra is commutative and associative, being a quotient of a subalgebra of $B[t]^n$.
The map $\beta$ sends $m\in\mathcal N_2$ to $w_m$ and $p_a$ to $-\sum_mq_{a,m}w_m$, so it is onto with kernel spanned by the $Q_a$, and the law lies in the chart $(\mathcal P,\mathcal C)$.
For a cubic monomial $m=x_ix_jx_k$ the product $x_ix_jx_k$ in $\mathfrak A/t\mathfrak A$ is the class of $t^3\operatorname{ev}(m)$, which is $\sum_s\omega(\operatorname{ev}(m))_sl_s$ by the expansion used above.
Rules (i) and (ii) of \cref{app:PC1:lem2} give the classifying homomorphism, and rule (iii) gives $\tau\mapsto0$.

(v) Fix $m\ge3$ and let $T(t)$ be the multiplication tensor of order $m$ of $\mathfrak A$ in the basis of (iii), a tensor over $B[t]$.
Over $B[t,t^{-1}]$ it is the multiplication tensor of the split algebra of rank $n$ written in another basis, so its rank is at most $n$.
By \cref{src:14.9:lem1}, $\tR_B(T(0))\le n$, and $T(0)$ is the multiplication tensor of $\mathfrak A/t\mathfrak A$.
\end{proof}

Two elementary facts about formal power series are used to compare the universal law with the laws that come from configurations.
The first provides points on varying quadrics.
The second replaces the statement that a morphism with surjective differential is dominant; it is valid in every characteristic, and it applies in a situation where the source of the morphism is not known to be irreducible.

\begin{lemma}\label{app:PC1:lem8}
Let $B$ be a ring, let $\sigma=(\sigma_1,\dots,\sigma_N)$ be variables, and let $G_1,\dots,G_c$ be polynomials in $z_1,\dots,z_c$ with coefficients in $B[\sigma]$.
Let $z^0\in B^c$ be such that $G(0,z^0)=0$ and such that the determinant of the matrix $J_0=(\partial G_a/\partial z_b)(0,z^0)$ is a unit of $B$.
Then there is exactly one $z\in B[[\sigma]]^c$ with constant term $z^0$ and $G(\sigma,z)=0$.
\end{lemma}

\begin{proof}
Let $\mathfrak n$ be the ideal of $B[[\sigma]]$ generated by the $\sigma_i$.
Suppose that $z_k\in B[[\sigma]]^c$ has constant term $z^0$ and satisfies $G(\sigma,z_k)\equiv0$ modulo $\mathfrak n^k$, for some $k\ge1$; for $k=1$ take $z_1=z^0$.
Let $\theta$ be a vector with entries in $\mathfrak n^k$.
The Taylor expansion of the polynomials $G_a$ at $z_k$ gives
\[
G(\sigma,z_k+\theta)\equiv G(\sigma,z_k)+J_0\,\theta\pmod{\mathfrak n^{k+1}},
\]
because the Jacobian matrix at $(\sigma,z_k)$ is congruent to $J_0$ modulo $\mathfrak n$ and the terms of higher order in $\theta$ lie in $\mathfrak n^{2k}$.
Since $J_0$ is invertible, there is a $\theta$, unique modulo $\mathfrak n^{k+1}$, for which the right side vanishes modulo $\mathfrak n^{k+1}$.
Put $z_{k+1}=z_k+\theta$.
The sequence $z_k$ converges in $B[[\sigma]]^c$ to a solution, and the uniqueness at each step gives the uniqueness of the solution.
\end{proof}

\begin{lemma}\label{app:PC1:lem9}
Let $k$ be a field and let $y_1,\dots,y_M\in k[[\sigma_1,\dots,\sigma_N]]$.
If the homogeneous parts of degree one of $y_1,\dots,y_M$ are linearly independent over $k$, then $y_1,\dots,y_M$ are algebraically independent over $k$.
\end{lemma}

\begin{proof}
Subtracting the constant terms changes a polynomial relation among the $y_i$ into another one, so we may assume that the $y_i$ have no constant term.
After a linear change of the variables $\sigma$ we may assume that the part of degree one of $y_i$ is $\sigma_i$, for $i\le M$.
Let $G$ be a nonzero polynomial in $M$ variables over $k$, and let $G_d$ be its nonzero homogeneous part of lowest degree $d$.
A monomial of degree $d'$ in the $y_i$ is a power series without terms of degree below $d'$, and its part of degree $d'$ is the same monomial in the $\sigma_i$.
Hence $G(y_1,\dots,y_M)$ has no terms of degree below $d$, and its part of degree $d$ is $G_d(\sigma_1,\dots,\sigma_M)\ne0$.
So $G(y_1,\dots,y_M)\ne0$.
\end{proof}

We come to the ring of configurations.
A configuration involves points on quadrics, and points on a general quadric cannot be written as polynomials in parameters.
Following a standard device, we adjoin the coordinates of the points as new variables, subject to the equations of the quadrics, and we invert the determinants that allow $c$ of the coordinates of each point to be recovered from the others.

Fix a set $\mathcal Z\subseteq\{1,\dots,e\}$ of $c$ indices.
The coordinates $x_i$ with $i\in\mathcal Z$ are called dependent and the others free.
Let $R_0$ be the polynomial ring over $\Z$ in the following variables: the coefficients $f_{a,m}$ of $c$ polynomials
\[
F_a=\sum_{\deg m\le2}f_{a,m}\,m\qquad(1\le a\le c),
\]
where $m$ runs over all monomials of degree at most two; the free coordinates $x_{v,i}$, $i\notin\mathcal Z$, of $n$ points $\xi_1,\dots,\xi_n$; and the entries of a $g\times g$ matrix $\Omega$.
Adjoin the dependent coordinates $x_{v,i}$, $i\in\mathcal Z$, of the $n$ points as further variables, impose the equations
\[
F_a(\xi_v)=0\qquad(1\le a\le c,\ 1\le v\le n),
\]
and invert $\det\Omega$ and the determinants
\[
j_v=\det\Bigl(\frac{\partial F_a}{\partial x_i}(\xi_v)\Bigr)_{1\le a\le c,\ i\in\mathcal Z}\qquad(1\le v\le n).
\]
We call the resulting ring $P$.
It depends on $e$, $c$, $g$ and $\mathcal Z$.
For $c=0$ there are no polynomials $F_a$ and no dependent coordinates, and $P$ is the localization at $\det\Omega$ of the polynomial ring in the coordinates of the points and the entries of $\Omega$.

\begin{lemma}\label{app:PC1:lem10}
The ring $P$ is flat over $\Z$.
In particular $P$ and all its localizations are torsion-free as abelian groups.
\end{lemma}

\begin{proof}
Before $\det\Omega$ is inverted, $P$ is obtained from $R_0$ by adjoining $nc$ variables, dividing by $nc$ equations and inverting the product of the $j_v$.
The equation $F_a(\xi_v)=0$ contains only the adjoined variables $x_{v,i}$ of the same label $v$.
So the Jacobian matrix of the $nc$ equations with respect to the $nc$ adjoined variables is block diagonal, and its determinant is the product of the $j_v$, which is invertible.
By the Jacobian criterion, see the sections on smooth and \'etale ring maps in \cite{Stacks}, such an algebra is \'etale over $R_0$, and in particular flat.
Since $R_0$ is flat over $\Z$, so is $P$.
\end{proof}

Let $(\mathcal P,\mathcal C)$ be a pivot choice.
Write $F^{(2)}_a$ for the leading form of $F_a$ and $F^{(2)}$ for the tuple of these forms.
Let $\varepsilon_{\mathcal P}$ be the determinant of the matrix $(m(\xi_v))$ with $v\le n_0$ and $m\in\mathcal M_2$, and put
\[
P_{\mathcal P,\mathcal C}=P\bigl[\bigl(\pi_{\mathcal P}(F^{(2)})\,\Delta_{\mathcal C}(F^{(2)})\,\varepsilon_{\mathcal P}\bigr)^{-1}\bigr].
\]
Over $P_{\mathcal P,\mathcal C}$ let $\Gamma$ be the matrix of the coefficients of the forms $F^{(2)}_a$ at the pivots, and put
\[
Q=\Gamma^{-1}F^{(2)},\qquad D=\Gamma^{-1}\bigl(F-F^{(2)}\bigr).
\]
Then $Q$ is normalized at $\mathcal P$, its consequence minor is a unit by \eqref{eq:PC1:minors}, and $(Q_a+D_a)(\xi_v)=0$.
So $(Q,D,\xi,\Omega)$ is a configuration over $P_{\mathcal P,\mathcal C}$ for the chart $(\mathcal P,\mathcal C)$, provided this ring is not zero.
We call it the universal configuration.
By \cref{app:PC1:lem7} it gives an algebra $\mathfrak A_{\mathcal P,\mathcal C}$ over $P_{\mathcal P,\mathcal C}[t]$ and a classifying homomorphism
\[
\psi_{\mathcal P,\mathcal C}\colon U_{\mathcal P,\mathcal C}\longrightarrow P_{\mathcal P,\mathcal C}.
\]

The rings $P_{\mathcal P,\mathcal C}$ for different pivot choices are localizations of the same ring $P$, and the constructions agree where two of them are defined.

\begin{lemma}\label{app:PC1:lem11}
Let $(\mathcal P,\mathcal C)$ and $(\mathcal P',\mathcal C')$ be pivot choices, and let $\delta$, $\delta'$ and $\iota$ be as in \cref{app:PC1:lem4}.
Then
\[
P_{\mathcal P,\mathcal C}\bigl[\psi_{\mathcal P,\mathcal C}(\delta)^{-1}\bigr]=P_{\mathcal P',\mathcal C'}\bigl[\psi_{\mathcal P',\mathcal C'}(\delta')^{-1}\bigr]
\]
as localizations of $P$.
Call this ring $P_\cap$.
The composite of $\psi_{\mathcal P',\mathcal C'}$ with the localization map to $P_\cap$ is equal to the composite of $\iota\colon U_{\mathcal P',\mathcal C'}\to U_{\mathcal P,\mathcal C}[\delta^{-1}]$ with the extension of $\psi_{\mathcal P,\mathcal C}$ to $U_{\mathcal P,\mathcal C}[\delta^{-1}]$.
\end{lemma}

\begin{proof}
By \eqref{eq:PC1:minors}, $\psi_{\mathcal P,\mathcal C}(\delta)$ is the product of $\pi_{\mathcal P'}(F^{(2)})\Delta_{\mathcal C'}(F^{(2)})$ and a unit of $P_{\mathcal P,\mathcal C}$.
So the left ring is the localization of $P$ at the product of the four minors and of $\varepsilon_{\mathcal P}$, and the right ring is the localization at the product of the four minors and of $\varepsilon_{\mathcal P'}$.
Let $P_1$ be the left ring.
Over $P_1$ both tuples $Q=\Gamma^{-1}F^{(2)}$ and $Q'=\Gamma'^{-1}F^{(2)}$ are defined.
Let $Y\subseteq P_1^{\,n_0}$ be the module spanned by the vectors of values at the base points of all monomials of degree at most two.
Since the points lie on the quadrics $Q_a+D_a$, the vector of values of each pivot $p_a$ is a combination of the vectors of values of the monomials of $\mathcal M_2$.
So $Y$ is spanned by the latter, and since $\varepsilon_{\mathcal P}$ is a unit, $Y=P_1^{\,n_0}$.
For the same reason $Y$ is spanned by the $n_0$ vectors of values of the monomials of $\mathcal M'_2$.
These are $n_0$ generators of a free module of rank $n_0$, so they form a basis, and $\varepsilon_{\mathcal P'}$ is a unit of $P_1$.
By symmetry $\varepsilon_{\mathcal P}$ is a unit of the right ring, and the two rings coincide.

Over $P_\cap$ we have two configurations, for the two charts, with the same points and the same matrix $\Omega$.
Their vectors $\chi_s$ are the same.
Their weights are the same: by \cref{app:PC1:lem7}(i) the weights of the first configuration annihilate all polynomials of degree at most two, in particular the monomials of $\mathcal M'_2$, and the weights of the second configuration are determined by this property and by their values $\Omega_s$ at the extra labels.
By \cref{app:PC1:lem7}(iii) each of the two algebras $\mathfrak A$ contains the vectors $t^{\deg m}\operatorname{ev}(m)$ for all monomials $m$ of degree at most two, and each is spanned by some of these vectors and the $t^3\chi_s$.
So the two algebras are the same subalgebra of $P_\cap[t]^n$, with the same elements $t\operatorname{ev}(x_i)$ and $t^3\chi_s$.
The structural law $\mathfrak A/t\mathfrak A$ over $P_\cap$ thus lies in both charts.
Its classifying homomorphism for the chart $(\mathcal P',\mathcal C')$ is $\psi_{\mathcal P',\mathcal C'}$ followed by the localization.
On the other hand this law is the base change of the universal graded law of $(\mathcal P,\mathcal C)$ along $\psi_{\mathcal P,\mathcal C}$, and over $U_{\mathcal P,\mathcal C}[\delta^{-1}]$ the latter is the base change of the universal graded law of $(\mathcal P',\mathcal C')$ along $\iota$.
The uniqueness in \cref{app:PC1:lem2} gives the equality of the two homomorphisms.
\end{proof}

We now define witnesses.
Let $k$ be an algebraically closed field, and let $F^0_1,\dots,F^0_c\in k[x]$ be polynomials of degree two.
For a point $\xi\in k^e$ with $F^0_a(\xi)=0$ for all $a$, the tangent space at $\xi$ is the space of vectors $\eta\in k^e$ with $dF^0_a(\xi)\cdot\eta=0$ for all $a$, where $dF^0_a(\xi)$ is the row of the partial derivatives of $F^0_a$ at $\xi$.
Suppose that the determinant $j$ of the partial derivatives of the $F^0_a$ with respect to the dependent coordinates does not vanish at $\xi$.
Then a tangent vector at $\xi$ is determined by its free coordinates, which are arbitrary.
Moreover, for $1\le a\le c$ and $u\in\{1,x_1,\dots,x_e\}$ there is a unique vector $\partial_{a,u}\xi\in k^e$ whose free coordinates are zero and which satisfies
\begin{equation}\label{eq:PC1:displacement}
dF^0_b(\xi)\cdot\partial_{a,u}\xi=-\delta_{ab}\,u(\xi)\qquad(1\le b\le c).
\end{equation}
It is the derivative of the point when the coefficient of $u$ in $F^0_a$ varies and the free coordinates of the point are kept fixed.
For a tuple $f=(f_1,\dots,f_g)$ of polynomials and a vector $\eta\in k^e$ we write $\nabla f(\xi)\cdot\eta\in k^g$ for the vector of the derivatives of the $f_s$ at $\xi$ in the direction $\eta$, and we use the standard scalar product on $k^g$.

\begin{definition}\label{app:PC1:def5}
Let $k$ be an algebraically closed field.
A witness for $(e,c,g)$ over $k$, with dependent coordinates $\mathcal Z$, consists of polynomials $F^0_1,\dots,F^0_c\in k[x]$ of degree two, a pivot choice $(\mathcal P,\mathcal C)$ and points $\xi^0_1,\dots,\xi^0_n\in k^e$ with the following properties.
\begin{enumerate}[label=(W\arabic*)]
\item Each point lies on the $c$ quadrics, $F^0_a(\xi^0_v)=0$, and the determinant $j_v$ does not vanish at it.
\item The pivot minor $\pi_{\mathcal P}$ and the consequence minor $\Delta_{\mathcal C}$ of the leading forms of the $F^0_a$ are not zero.
\item The matrix $(m(\xi^0_v))$, with $v\le n_0$ and $m\in\mathcal M_2$, is invertible.
\item Let $\Lambda_v$ be the Lagrange polynomials of the base points in the span of $\mathcal M_2$, let $b_s=\xi^0_{n_0+s}$, and put
\[
\omega^0_{n_0+s}=\mathbf e_s,\qquad \omega^0_v=-\bigl(\Lambda_v(b_1),\dots,\Lambda_v(b_g)\bigr)\quad(v\le n_0).
\]
Let $f=(f_1,\dots,f_g)$ be a tuple of polynomials in the span of $\mathcal M_3$ over $k$ such that
\begin{enumerate}[label=(\alph*)]
\item $f(\xi^0_v)=0$ for all $v$;
\item $\omega^0_v\cdot\bigl(\nabla f(\xi^0_v)\cdot\eta\bigr)=0$ for all $v$ and all tangent vectors $\eta$ at $\xi^0_v$;
\item $\sum_{v=1}^n\omega^0_v\cdot\bigl(\nabla f(\xi^0_v)\cdot\partial_{a,u}\xi^0_v\bigr)=0$ for $1\le a\le c$ and $u\in\{1,x_1,\dots,x_e\}$.
\end{enumerate}
Then $f=0$.
\end{enumerate}
\end{definition}

In most cases below the conditions (a) and (b) alone force $f=0$.
The conditions (c) are needed for $c=5$ and $c=6$.
For $c=0$ there are no quadrics, (W1) and (W2) are empty, every vector is tangent, and there are no conditions (c).
A permutation of the coordinates carries a witness to a witness, so the set $\mathcal Z$ can be taken to be the same for all witnesses with given $e$ and $c$.

Condition (W4) is the dual form of a statement about a differential, as the proof of the next proposition shows.
The proposition is the place where the witnesses are used.

\begin{proposition}\label{app:PC1:prop2}
Fix $e$, $c$, $g$ and $\mathcal Z$.
Suppose that for every prime field there is a witness for $(e,c,g)$ with dependent coordinates $\mathcal Z$ over an algebraic closure of that field.
Then for every pivot choice $(\mathcal P,\mathcal C)$ the following hold.
\begin{enumerate}[label=(\roman*)]
\item For every field $k$ the homomorphism $\psi_{\mathcal P,\mathcal C}\otimes k\colon U_{\mathcal P,\mathcal C}\otimes k\to P_{\mathcal P,\mathcal C}\otimes k$ is injective.
\item The homomorphism $\psi_{\mathcal P,\mathcal C}$ is additively pure.
\item The universal graded law of the chart has multiplication rate at most $n$ over $U_{\mathcal P,\mathcal C}$.
\item For every algebraically closed field $k$ and every homomorphism $U_{\mathcal P,\mathcal C}\to k$, the base change of the universal graded law to $k$ is smoothable.
\end{enumerate}
\end{proposition}

The idea of the proof is this.
Near a witness the ring of configurations maps to a ring of formal power series in the parameters of the configuration.
The images of the coordinates $q_{a,m}$ and $\varphi_{s,m}$ of the chart are power series, and (W4) says that their parts of degree one are linearly independent.
By \cref{app:PC1:lem9} they are algebraically independent, which gives (i) in the chart of the witness.
\Cref{app:PC1:lem4,app:PC1:lem11} carry (i) to the other charts.
The rest is the pattern of the proof of \cref{src:15.1}.

\begin{proof}
Step 1 (the assertions (ii), (iii), (iv) follow from (i)).
Let $U=U_{\mathcal P,\mathcal C}$, $P'=P_{\mathcal P,\mathcal C}$ and $\psi=\psi_{\mathcal P,\mathcal C}$.
If $U=0$ there is nothing to prove, so let $U\ne0$; then $U\otimes\Q\ne0$, and $P'\ne0$ by (i).
By (i) for $k=\Q$, and since $U$ is torsion-free, $\psi$ is injective.
By (i) for $k=\F_p$ the map $U/pU\to P'/pP'$ is injective for every prime $p$.
The ring $P'$ is torsion-free by \cref{app:PC1:lem10}.
So \cref{src:14.8:lem1} applies and $\psi$ is additively pure, which is (ii).
By \cref{app:PC1:lem7}, the base change of the universal graded law along $\psi$ is the algebra $\mathfrak A_{\mathcal P,\mathcal C}/t\mathfrak A_{\mathcal P,\mathcal C}$, and its multiplication rate over $P'$ is at most $n$.
\Cref{src:2.5} gives the same bound over $U$, which is (iii).
For (iv), apply \cref{app:PC1:lem6} to the universal graded law over $U_k=U\otimes k$, to the homomorphism $\psi\otimes k$, which is injective by (i), and to the algebra $\mathfrak A_{\mathcal P,\mathcal C}\otimes k$ over $(P'\otimes k)[t]$.
Its hypotheses hold by \cref{app:PC1:lem7}(iii) and (iv).

Step 2 (reduction of (i) to algebraically closed fields).
Let $k$ be a field, $k_0$ its prime field and $\bar k_0$ an algebraic closure of $k_0$.
If $\psi\otimes\bar k_0$ is injective, then so is $\psi\otimes k_0$, because $U\otimes k_0\to U\otimes\bar k_0$ is injective.
Then $\psi\otimes k$ is injective, because $k$ is flat over $k_0$.
So it suffices to prove (i) when $k$ is the algebraic closure of a prime field over which a witness is given.
We fix such a $k$ and a witness $(F^0,(\mathcal P_k,\mathcal C_k),\xi^0)$.

Step 3 (power series at the witness).
In this step and the next two we write $(\mathcal P,\mathcal C)$ for the pivot choice $(\mathcal P_k,\mathcal C_k)$ of the witness.
Introduce one variable for each variable of the polynomial ring $R_0$: variables $\sigma_{a,m}$ for the coefficients $f_{a,m}$, variables $\sigma_{v,i}$ with $i\notin\mathcal Z$ for the free coordinates of the points, and variables $\sigma_{s,s'}$ for the entries of $\Omega$.
Let $k[[\sigma]]$ be the ring of power series in all these variables.
We define a homomorphism $\rho\colon P_{\mathcal P,\mathcal C}\otimes k\to k[[\sigma]]$.
It maps $f_{a,m}$ to $f^0_{a,m}+\sigma_{a,m}$, where $f^0_{a,m}$ are the coefficients of $F^0_a$.
It maps a free coordinate $x_{v,i}$ to $\xi^0_{v,i}+\sigma_{v,i}$, and $\Omega$ to the identity matrix plus the matrix $(\sigma_{s,s'})$.
For each label $v$, the dependent coordinates of $\xi_v$ are mapped to the power series with constant terms $\xi^0_{v,i}$ that solve the $c$ equations $F_a(\xi_v)=0$.
These exist and are unique by \cref{app:PC1:lem8} and (W1).
The elements that are inverted in $P_{\mathcal P,\mathcal C}$ are mapped to power series with nonzero constant terms, by (W1), (W2) and (W3), hence to units.
So $\rho$ is well defined.
For an element $y$ of $P_{\mathcal P,\mathcal C}\otimes k$ we write $\hat y=\rho(y)$, and for a power series $\hat y$ we write $\hat y^{(1)}$ for its homogeneous part of degree one, a linear form in $\sigma$.
We apply the same notation to vectors.

We compute the parts of degree one of the points.
Let $\Sigma'$ be the set of the variables $\sigma$ other than the $\sigma_{a,m}$ with $\deg m=2$.
Modulo the variables outside $\Sigma'$, the linear part of the identity $F_b(\hat\xi_v)=0$ reads
\[
dF^0_b(\xi^0_v)\cdot\hat\xi^{(1)}_v+\sum_{u}\sigma_{b,u}\,u(\xi^0_v)=0\qquad(1\le b\le c),
\]
where $u$ runs over $1,x_1,\dots,x_e$.
By \eqref{eq:PC1:displacement} this gives
\begin{equation}\label{eq:PC1:linearpoint}
\hat\xi^{(1)}_v\equiv\eta_v+\sum_{a,u}\sigma_{a,u}\,\partial_{a,u}\xi^0_v ,
\end{equation}
where $\eta_v$ is the tangent vector at $\xi^0_v$ with free coordinates $\sigma_{v,i}$, and the congruence is modulo the variables outside $\Sigma'$.

Step 4 (the linear parts of the coordinates of the chart).
Let $\hat q_{a,m}$ and $\hat\varphi_{s,m}$ be the images under $\rho\circ\psi$ of the coordinates of the chart.
We claim that the $ch+g\nu$ linear forms $\hat q^{(1)}_{a,m}$ and $\hat\varphi^{(1)}_{s,m}$ are linearly independent.
Equivalently, the linear map that sends a vector of values of the variables $\sigma$ to the values of these forms is onto.

By definition $\hat q$ is the matrix of the coefficients at $\mathcal N_2$ of the tuple $\hat\Gamma^{-1}\hat F^{(2)}$.
It involves only the variables $\sigma_{a,m}$ with $\deg m=2$.
If only the variables $\sigma_{a,m}$ with $m\in\mathcal N_2$ are given nonzero values, the matrix $\hat\Gamma$ is the constant matrix $\Gamma^0$ of the witness, and $\hat q^{(1)}=(\Gamma^0)^{-1}(\sigma_{a,m})$.
So the forms $\hat q^{(1)}_{a,m}$, restricted to these variables, are linearly independent.

Next we show that the forms $\hat\varphi^{(1)}_{s,m}$, restricted to the variables of $\Sigma'$, are linearly independent.
The two facts together give the claim: to reach prescribed values of all the forms, choose values of the $\sigma_{a,m}$ with $m\in\mathcal N_2$ that give the prescribed values of the $\hat q^{(1)}$, and correct the values of the $\hat\varphi^{(1)}$ by values of the variables of $\Sigma'$, on which the $\hat q^{(1)}$ do not depend.

From now on we set the variables outside $\Sigma'$ equal to zero.
Let $\hat\omega_v$ be the images of the weights of the universal configuration.
Their constant terms are the vectors $\omega^0_v$ of (W4), by \eqref{eq:PC1:weights} with $\Omega$ the identity.
For a polynomial $f$ with coefficients in $k$ the image of its moment is $\sum_vf(\hat\xi_v)\hat\omega_v$, with part of degree one
\begin{equation}\label{eq:PC1:linearmoment}
\sum_{v}f(\xi^0_v)\,\hat\omega^{(1)}_v+\sum_v\bigl(\nabla f(\xi^0_v)\cdot\hat\xi^{(1)}_v\bigr)\,\omega^0_v .
\end{equation}
For $f=m\in\mathcal M_2$ the moment is zero, so \eqref{eq:PC1:linearmoment} vanishes.
For $f=m\in\mathcal N_3$ it is the vector $(\hat\varphi^{(1)}_{s,m})_s$, by \cref{app:PC1:lem7}(iv).

Consider now arbitrary vectors $\varpi_1,\dots,\varpi_n\in k^g$ and arbitrary values in $k$ of the variables $\sigma_{v,i}$ and $\sigma_{a,u}$, and the linear map $\Theta$ that sends these data to the family, indexed by $m\in\mathcal M_3$, of the vectors
\[
\Theta_m=\sum_{v}m(\xi^0_v)\,\varpi_v+\sum_v\bigl(\nabla m(\xi^0_v)\cdot\hat\xi^{(1)}_v\bigr)\,\omega^0_v\in k^g ,
\]
where $\hat\xi^{(1)}_v$ is evaluated by \eqref{eq:PC1:linearpoint}.
We show that $\Theta$ is onto.
A linear form on the target is given by vectors $c_m\in k^g$, $m\in\mathcal M_3$.
Let $f$ be the tuple of polynomials $\sum_mc_m\,m$ in the span of $\mathcal M_3$.
The value of the linear form on the image of $\Theta$ is
\[
\sum_mc_m\cdot\Theta_m=\sum_v\varpi_v\cdot f(\xi^0_v)+\sum_v\omega^0_v\cdot\bigl(\nabla f(\xi^0_v)\cdot\hat\xi^{(1)}_v\bigr).
\]
Suppose it vanishes for all data.
Varying the $\varpi_v$ we get (a) of (W4).
Varying the $\sigma_{v,i}$ we get (b), and varying the $\sigma_{a,u}$ we get (c), by \eqref{eq:PC1:linearpoint}.
Hence $f=0$ by (W4), and $\Theta$ is onto.

Let vectors $y_m\in k^g$, $m\in\mathcal N_3$, be given.
Choose data $(\varpi,\sigma)$ with $\Theta_m=0$ for $m\in\mathcal M_2$ and $\Theta_m=y_m$ for $m\in\mathcal N_3$.
Give the variables $\sigma_{v,i}$ and $\sigma_{a,u}$ these values, and give $\sigma_{s,s'}$ the value of the coordinate $s'$ of $\varpi_{n_0+s}$.
We claim that then $\hat\omega^{(1)}_v$ takes the value $\varpi_v$ for every $v$.
For the extra labels this holds by the choice of the $\sigma_{s,s'}$.
For $m\in\mathcal M_2$ the expression \eqref{eq:PC1:linearmoment} vanishes, and so does $\Theta_m$.
Subtracting, we find that the differences $d_v$ between the value of $\hat\omega^{(1)}_v$ and $\varpi_v$ satisfy $\sum_{v\le n_0}m(\xi^0_v)d_v=0$ for all $m\in\mathcal M_2$, so they vanish by (W3).
With the claim, \eqref{eq:PC1:linearmoment} for $m\in\mathcal N_3$ shows that the forms $\hat\varphi^{(1)}_{s,m}$ take the values $y_m$.
So these forms are linearly independent on the variables of $\Sigma'$.

Step 5 (the chart of the witness).
By Step 4 and \cref{app:PC1:lem9} the power series $\hat q_{a,m}$ and $\hat\varphi_{s,m}$ are algebraically independent over $k$.
So $\rho\circ(\psi_{\mathcal P,\mathcal C}\otimes k)$ is injective on the polynomial ring $k[q,\varphi]$.
It maps $\Delta$ to a unit, so it is injective on $U_{\mathcal P,\mathcal C}\otimes k=k[q,\varphi][\Delta^{-1}]$.
Hence $\psi_{\mathcal P,\mathcal C}\otimes k$ is injective.

Step 6 (the other charts).
Let $(\mathcal P',\mathcal C')$ be any pivot choice with $U_{\mathcal P',\mathcal C'}\otimes k\ne0$, and keep the notation $(\mathcal P,\mathcal C)$ for the pivot choice of the witness.
The chart $(\mathcal P,\mathcal C)$ is not empty over $k$, by (W2).
Let $\delta$, $\delta'$, $\iota$ and $P_\cap$ be as in \cref{app:PC1:lem4,app:PC1:lem11}.
By \cref{app:PC1:lem4}(ii), with the two charts exchanged, $\delta'\ne0$ in the domain $U_{\mathcal P',\mathcal C'}\otimes k$.
Consider the homomorphisms
\[
U_{\mathcal P',\mathcal C'}\otimes k\longrightarrow U_{\mathcal P',\mathcal C'}\otimes k\,[\delta'^{-1}]\xrightarrow{\ \iota\ }U_{\mathcal P,\mathcal C}\otimes k\,[\delta^{-1}]\longrightarrow P_\cap\otimes k .
\]
The first is injective because $\delta'\ne0$ in a domain.
The second is an isomorphism by \cref{app:PC1:lem4}(i).
The third is the localization at $\delta$ of $\psi_{\mathcal P,\mathcal C}\otimes k$, which is injective by Step 5; localization preserves injectivity, and $P_\cap=P_{\mathcal P,\mathcal C}[\psi_{\mathcal P,\mathcal C}(\delta)^{-1}]$.
By \cref{app:PC1:lem11} the composite is equal to $\psi_{\mathcal P',\mathcal C'}\otimes k$ followed by the localization map $P_{\mathcal P',\mathcal C'}\otimes k\to P_\cap\otimes k$.
Hence $\psi_{\mathcal P',\mathcal C'}\otimes k$ is injective.
If $U_{\mathcal P',\mathcal C'}\otimes k=0$ there is nothing to prove.
\end{proof}

\subsubsection{No quadratic relation}\label{sec:app:PC1:c0}

When $c=0$ there is only one pivot choice, $\mathcal P=\mathcal C=\emptyset$.
Then $\mathcal N_2$ and $\mathcal N_3$ consist of all monomials of degree two and three, $U_{\emptyset,\emptyset}=\Z[\varphi]$ is a polynomial ring, and there are no variables $\tau$.
By \cref{app:PC1:lem2} every structural law of type $(1,e,D_e,g)$ whose quadratic product is an isomorphism is a base change of the universal law: the products of two basis vectors of $V$ are taken as the basis of $W$, and this absorbs the top corrections.
A witness consists of points only, $n_0=1+e+D_e$ base points and $g$ extra points.
We show that witnesses exist for $g\le3$ in every characteristic.
The base points lie on the coordinate axes and on the planes spanned by two axes, and the Lagrange polynomials can be written down.

Let $k$ be an algebraically closed field, and choose $a_1,\dots,a_e\in k$ with $a_i\ne0,1$.
Write $\mathbf u_1,\dots,\mathbf u_e$ for the standard basis of $k^e$.
The base points are
\[
O=0,\qquad P_i=\mathbf u_i,\qquad R_i=a_i\mathbf u_i\quad(1\le i\le e),\qquad P_{ij}=\mathbf u_i+\mathbf u_j\quad(1\le i<j\le e).
\]
There are $1+2e+\binom e2=1+e+D_e$ of them.

\begin{lemma}\label{app:PC1:lem12}
The polynomials
\begin{gather*}
\Lambda_{R_i}=\frac{x_i(x_i-1)}{a_i(a_i-1)},\qquad \Lambda_{P_{ij}}=x_ix_j,\qquad
\Lambda_{P_i}=\frac{x_i(a_i-x_i)}{a_i-1}-\sum_{j\ne i}x_ix_j,\\
\Lambda_O=1-\sum_{v\ne O}\Lambda_v
\end{gather*}
take the value one at their own base point and zero at the other base points.
Consequently the matrix of the values of the monomials of degree at most two at the base points is invertible, and these polynomials are the Lagrange polynomials of the base points.
\end{lemma}

\begin{proof}
The polynomial $\Lambda_{R_i}$ vanishes where $x_i\in\{0,1\}$, which includes every base point except $R_i$, and it is one at $R_i$.
The polynomial $x_ix_j$ vanishes unless both coordinates $i$ and $j$ are nonzero, which among the base points happens only at $P_{ij}$.
At a base point with $x_i=0$ the polynomial $\Lambda_{P_i}$ vanishes.
At $P_i$ it is $(a_i-1)/(a_i-1)=1$, at $R_i$ it is $a_i\cdot0-0=0$, and at $P_{ij}$ or $P_{ji}$ it is $1-1=0$.
Each $\Lambda_v$ with $v\ne O$ is a multiple of some coordinate and vanishes at $O$, so $\Lambda_O$ is one at $O$ and zero at the other base points.
The linear map from the span of the monomials of degree at most two to $k^{n_0}$ that sends a polynomial to its values at the base points is onto, since the $\Lambda_v$ are mapped to the standard basis.
Both spaces have dimension $n_0$, so the map is bijective.
\end{proof}

Next we describe the polynomials of degree at most three that vanish at the base points.
They have $g$ components, but the description is the same for each component.

\begin{lemma}\label{app:PC1:lem13}
A tuple $f$ of $g$ polynomials of degree at most three vanishes at all base points if and only if
\begin{equation}\label{eq:PC1:decomposition}
\begin{aligned}
f={}&\sum_iC_i\,x_i(x_i-1)(x_i-a_i)+\sum_{i<j}\bigl(A_{ij}\,x_i^2x_j+B_{ij}\,x_ix_j^2-(A_{ij}+B_{ij})\,x_ix_j\bigr)\\
&+\sum_{i<j<l}T_{ijl}\,x_ix_jx_l
\end{aligned}
\end{equation}
with vectors $C_i$, $A_{ij}$, $B_{ij}$, $T_{ijl}$ in $k^g$.
These vectors are uniquely determined by $f$.
\end{lemma}

\begin{proof}
Every polynomial of the form \eqref{eq:PC1:decomposition} vanishes at the base points.
Indeed, every base point has $x_i\in\{0,1,a_i\}$, so the first sum vanishes there.
The other terms have at least two distinct variables as factors, so they vanish at $O$, $P_i$, $R_i$, and at $P_{ij}$ only the terms of the pair $\{i,j\}$ survive and add up to $A_{ij}+B_{ij}-(A_{ij}+B_{ij})=0$.
Conversely let $f$ vanish at the base points.
Its constant term is $f(O)=0$.
The restriction $f(s\mathbf u_i)$ is a polynomial in $s$ of degree at most three without constant term that vanishes at $1$ and $a_i$, so it is $C_is(s-1)(s-a_i)$, where $C_i$ is the coefficient of $x_i^3$.
This determines the coefficients of $x_i$, $x_i^2$ and $x_i^3$.
For $i<j$ let $A_{ij}$, $B_{ij}$ and $E_{ij}$ be the coefficients of $x_i^2x_j$, $x_ix_j^2$ and $x_ix_j$.
At $P_{ij}$ the monomials in $x_i$ alone and in $x_j$ alone add up to zero, as we have just seen, and the monomials that contain a third variable vanish.
So the value at $P_{ij}$ is $E_{ij}+A_{ij}+B_{ij}=0$.
The remaining monomials are the products $x_ix_jx_l$ of three distinct variables.
Uniqueness holds because the monomials that occur in \eqref{eq:PC1:decomposition} with the coefficients $C_i$, $A_{ij}$, $B_{ij}$, $T_{ijl}$ are $x_i^3$, $x_i^2x_j$, $x_ix_j^2$ and $x_ix_jx_l$, which are distinct.
\end{proof}

\begin{proposition}\label{app:PC1:prop3}
Let $k$ be an algebraically closed field, $e\ge1$ and $1\le g\le3$.
There are extra points $b_1,\dots,b_g\in k^e$ such that the base points $O,P_i,R_i,P_{ij}$ and the points $b_1,\dots,b_g$ form a witness for $(e,0,g)$ over $k$.
\end{proposition}

The proof shows more: a tuple $f$ of degree at most three that satisfies the conditions (a) and (b) of (W4) at the base points alone is zero.
The conditions at the extra points are not used.
We eliminate the coefficients of \eqref{eq:PC1:decomposition} in three groups, first the $C_i$, then the $A_{ij},B_{ij}$, then the $T_{ijl}$.
Each group gives a square linear system whose matrix depends polynomially on the extra points, and we show that its determinant is not the zero polynomial by exhibiting extra points, possibly equal to base points, at which it does not vanish.

\begin{proof}
Conditions (W1) and (W2) are empty, and (W3) holds by \cref{app:PC1:lem12}.
Since $c=0$, every vector is tangent, and condition (b) of (W4) says $\omega^0_v\cdot\partial_if(\xi^0_v)=0$ for all $v$ and all $i$.
The weights of the base points are $\omega^0_v=-(\Lambda_v(b_1),\dots,\Lambda_v(b_g))$; we write them $\omega_v$.

Let first $g=3$.
Let $f$ satisfy (a) and (b) at the base points.
By (a) and \cref{app:PC1:lem13}, $f$ has the form \eqref{eq:PC1:decomposition}.
We compute the derivatives of $f$ at base points on the axes and at the points $P_{ij}$.
For $s\in k$ the only term of \eqref{eq:PC1:decomposition} whose derivative in the direction $i$ does not vanish at $s\mathbf u_i$ is the first, because every other term has, after differentiation by $x_i$, a factor $x_j$ with $j\ne i$.
So $\partial_if(s\mathbf u_i)=C_i\,\gamma_i'(s)$ with $\gamma_i(s)=s(s-1)(s-a_i)$.
At the three roots $0,1,a_i$ the derivative $\gamma_i'$ is the product of the differences to the two other roots, namely $a_i$, $1-a_i$ and $a_i(a_i-1)$, which are not zero.
So (b) at $O$, $P_i$, $R_i$ in the direction $i$ gives
\[
\omega_O\cdot C_i=\omega_{P_i}\cdot C_i=\omega_{R_i}\cdot C_i=0 .
\]
Let $\delta_i(b_1,b_2,b_3)$ be the determinant of the matrix with rows $\omega_O,\omega_{P_i},\omega_{R_i}$; it is a polynomial in the coordinates of the extra points.
At $(b_1,b_2,b_3)=(O,P_i,R_i)$ the three rows are $-(1,0,0)$, $-(0,1,0)$, $-(0,0,1)$ by \cref{app:PC1:lem12}, so $\delta_i\ne0$.
Where $\delta_i\ne0$ we get $C_i=0$.

Assume now that all $C_i$ vanish and fix $i<j$; write $A=A_{ij}$ and $B=B_{ij}$.
At a point $s\mathbf u_i$ the derivative in the direction $j$ receives a contribution only from the terms of the pair $\{i,j\}$: the terms of the pairs $\{j,l\}$ and $\{i,l\}$ with $l\ne i,j$ and the products of three variables have, after differentiation by $x_j$, a factor $x_l$ that vanishes there.
We get
\[
\partial_jf(s\mathbf u_i)=As^2-(A+B)s=s\bigl((s-1)A-B\bigr),\qquad
\partial_if(s\mathbf u_j)=s\bigl((s-1)B-A\bigr),
\]
and at $P_{ij}$ the same reasoning gives $\partial_if(P_{ij})=2A+B-(A+B)=A$ and $\partial_jf(P_{ij})=B$.
Condition (b) at $P_i$, $R_i$, $P_j$, $R_j$, $P_{ij}$ gives the six scalar equations
\begin{equation}\label{eq:PC1:pairsix}
\begin{gathered}
\omega_{P_i}\cdot B=0,\qquad \omega_{R_i}\cdot\bigl((a_i-1)A-B\bigr)=0,\qquad
\omega_{P_j}\cdot A=0,\qquad \omega_{R_j}\cdot\bigl((a_j-1)B-A\bigr)=0,\\
\omega_{P_{ij}}\cdot A=0,\qquad \omega_{P_{ij}}\cdot B=0,
\end{gathered}
\end{equation}
where we divided the equations at $R_i$ and $R_j$ by $a_i$ and $a_j$.
These are six linear equations in the six coordinates of $A$ and $B$, and we let $\delta_{ij}$ be the determinant of their matrix, a polynomial in the extra points.
To see that it is not zero, put $b_1=\mu\mathbf u_i$, $b_2=\nu\mathbf u_j$ and $b_3=\sigma\mathbf u_i+\varsigma\mathbf u_j$ with $\mu\notin\{0,1,a_i\}$, $\nu\notin\{0,1,a_j\}$ and $\sigma,\varsigma\ne0$.
By \cref{app:PC1:lem12},
\[
\omega_{P_{ij}}=-(0,0,\sigma\varsigma),\qquad
\omega_{P_i}=-\Bigl(\frac{\mu(a_i-\mu)}{a_i-1},\,0,\,*\Bigr),\qquad
\omega_{R_i}=-\Bigl(\frac{\mu(\mu-1)}{a_i(a_i-1)},\,0,\,*\Bigr),
\]
and symmetrically $\omega_{P_j}$ and $\omega_{R_j}$ have first coordinate zero and second coordinate not zero; the stars denote entries that we do not need.
The last two equations of \eqref{eq:PC1:pairsix} give $A_3=B_3=0$, where the index denotes the coordinate.
Then the equation at $P_i$ gives $B_1=0$ and the equation at $P_j$ gives $A_2=0$.
The equation at $R_i$ gives $(a_i-1)A_1-B_1=0$, hence $A_1=0$, and the equation at $R_j$ gives $B_2=0$.
So the system has only the zero solution, and $\delta_{ij}\ne0$.
Where $\delta_{ij}\ne0$ we get $A_{ij}=B_{ij}=0$.

Assume finally that all $C_i$, $A_{ij}$, $B_{ij}$ vanish, so that $f=\sum T_{ijl}x_ix_jx_l$, and fix $i<j<l$.
At $P_{ij}$ the derivative of $f$ in the direction $l$ is $T_{ijl}$, since a product $x_{i'}x_{j'}x_l$ differentiated by $x_l$ is $x_{i'}x_{j'}$, which is nonzero at $P_{ij}$ only for $\{i',j'\}=\{i,j\}$.
So (b) gives $\omega_{P_{ij}}\cdot T_{ijl}=\omega_{P_{il}}\cdot T_{ijl}=\omega_{P_{jl}}\cdot T_{ijl}=0$.
Let $\delta_{ijl}$ be the determinant of the matrix with rows $\omega_{P_{ij}},\omega_{P_{il}},\omega_{P_{jl}}$.
At $(b_1,b_2,b_3)=(P_{ij},P_{il},P_{jl})$ it is $-1$, by \cref{app:PC1:lem12}.
Where $\delta_{ijl}\ne0$ we get $T_{ijl}=0$.

The product of all the polynomials $\delta_i$, $\delta_{ij}$, $\delta_{ijl}$ is not zero, because a polynomial ring over a field is a domain.
Since $k$ is infinite, there are extra points $b_1,b_2,b_3$ at which it does not vanish.
For these extra points every $f$ that satisfies (a) and (b) at the base points is zero, which proves (W4).

Let now $g\in\{1,2\}$.
Choose $b_1,b_2,b_3$ as in the case $g=3$, and use $b_1,\dots,b_g$ as extra points.
The weight of a base point for $g$ components consists of the first $g$ coordinates of its weight for three components.
Let $f$ be a tuple of $g$ polynomials that satisfies (a) and (b) at the base points, and let $\tilde f$ be the tuple of three polynomials obtained by adding $3-g$ zero components.
Then $\tilde f$ vanishes at the base points, and its weighted derivatives for three components are equal to the weighted derivatives of $f$ for $g$ components.
By the case $g=3$, $\tilde f=0$, hence $f=0$.
\end{proof}

\subsubsection{Products of hyperboloids}\label{sec:app:PC1:hyp}

When the law has quadratic relations, the points of a witness lie on $c$ quadrics, and the polynomials of degree at most three are restricted to these quadrics.
We use quadrics of a special shape.
A small number of coordinates carries a variety $X$, which we call the core, and the remaining coordinates $y_1,\dots,y_r$ are free.
The base points lie on $X\times\{0\}$, on the axes $X\times k\mathbf u_i$ and at the points of the form $(\vartheta,\mathbf u_i+\mathbf u_j)$; this generalizes the configuration of \cref{sec:app:PC1:c0}.
A polynomial is split according to the set of free coordinates that occur in it, and the conditions of (W4) are used to eliminate one group of coefficients after another, as in the proof of \cref{app:PC1:prop3}.
For one and two relations the core is a product of hyperbolas $t_az_a=1$.
In this part we set up the general framework and treat $c=1$ and $c=2$.

\begin{definition}\label{app:PC1:def6}
Let $k$ be an algebraically closed field and $e_0,c\ge1$.
A core of embedding dimension $e_0$ with $c$ relations consists of polynomials $F^0_1,\dots,F^0_c\in k[x_1,\dots,x_{e_0}]$ of degree two, a set $\mathcal Z_0$ of $c$ dependent coordinates and a pivot choice $(\mathcal P_0,\mathcal C_0)$ for $e_0$ variables and $c$ relations, such that the following hold.
\begin{enumerate}[label=(K\arabic*)]
\item The set $X\subseteq k^{e_0}$ of common zeros of the $F^0_a$ is irreducible, and the determinant of the partial derivatives of the $F^0_a$ with respect to the dependent coordinates vanishes at no point of $X$.
\item The pivot minor $\pi_{\mathcal P_0}$ and the consequence minor $\Delta_{\mathcal C_0}$ of the leading forms of the $F^0_a$ are not zero.
\item The functions $1,x_1,\dots,x_{e_0}$ on $X$ are linearly independent.
\end{enumerate}
We write $\mathcal M^0_2$ and $\mathcal M^0_3$ for the sets $\mathcal M_2$ and $\mathcal M_3$ of \cref{app:PC1:def1} for this pivot choice, $\mathcal M^0_1=\{1,x_1,\dots,x_{e_0}\}$, $\mathcal M^0_0=\{1\}$, and $A_2=\abs{\mathcal M^0_2}=1+e_0+D_{e_0}-c$.
\end{definition}

Let $r\ge0$ and $e=e_0+r$.
We write the coordinates of $k^e$ as $(x,y)$ with $x\in k^{e_0}$ and $y=(y_1,\dots,y_r)$, and $\mathbf u_1,\dots,\mathbf u_r$ for the standard basis of $k^r$.
The polynomials $F^0_a$, regarded as polynomials in $e$ variables, define $X\times k^r$.
We take the same dependent coordinates and the pivot choice $(\mathcal P,\mathcal C)$ for $e$ variables given by
\[
\mathcal P=\mathcal P_0,\qquad \mathcal C=\mathcal C_0\cup\{y_ip:1\le i\le r,\ p\in\mathcal P_0\}.
\]
For an exponent vector $\gamma\in\N^r$ we write $y^\gamma$ for the monomial in $y$ and $\abs\gamma$ for its degree.

\begin{lemma}\label{app:PC1:lem14}
In this situation the following hold.
\begin{enumerate}[label=(\roman*)]
\item The set $\mathcal C$ consists of $ce$ distinct cubic monomials.
The pivot minor of the leading forms at $\mathcal P$ is $\pi_{\mathcal P_0}$, and their consequence minor at $\mathcal C$ is $\pm\Delta_{\mathcal C_0}\pi_{\mathcal P_0}^{\,r}$; both are nonzero.
\item The sets $\mathcal M_2$ and $\mathcal M_3$ for $(\mathcal P,\mathcal C)$ are the disjoint unions of the sets $y^\gamma\mathcal M^0_{2-\abs\gamma}$, $\abs\gamma\le2$, and $y^\gamma\mathcal M^0_{3-\abs\gamma}$, $\abs\gamma\le3$.
\item The variety $X\times k^r$ satisfies (K1) with the same dependent coordinates.
A vector $(\eta_0,\eta_y)$ is tangent to $X\times k^r$ at $(t,y)$ if and only if $\eta_0$ is tangent to $X$ at $t$.
\end{enumerate}
\end{lemma}

\begin{proof}
(i) The monomials of $\mathcal C_0$ contain no $y$, and $y_ip=y_{i'}p'$ only if $i=i'$ and $p=p'$, so $\mathcal C$ has $ce_0+cr=ce$ elements.
Order the cubic forms $x_jF^{0,(2)}_a$, where $x_j$ runs over the variables of $k^{e_0}$, before the forms $y_iF^{0,(2)}_a$, and the monomials of $\mathcal C_0$ before the monomials $y_ip$.
A form $x_jF^{0,(2)}_a$ contains no $y$ and has zero coefficient at every $y_ip$.
A form $y_iF^{0,(2)}_a$ has zero coefficient at the monomials of $\mathcal C_0$ and at $y_{i'}p$ for $i'\ne i$, and its coefficient at $y_ip$ is the coefficient of $p$ in $F^{0,(2)}_a$.
So the matrix of the consequence minor is block diagonal, with one block for $\mathcal C_0$ and $r$ blocks equal to the transposed pivot matrix.

(ii) A monomial of degree at most three is $y^\gamma m$ with $m$ a monomial in $x$.
It lies in $\mathcal P$ if and only if $\gamma=0$ and $m\in\mathcal P_0$, and it lies in $\mathcal C$ if and only if either $\gamma=0$ and $m\in\mathcal C_0$, or $\abs\gamma=1$ and $m\in\mathcal P_0$.
So $y^\gamma m$ lies outside $\mathcal P\cup\mathcal C$ exactly when $\gamma=0$ and $m\in\mathcal M^0_3$, or $\abs\gamma=1$ and $m\in\mathcal M^0_2$, or $\abs\gamma\ge2$ and $\deg m\le3-\abs\gamma$.
The same reasoning in degree at most two gives the assertion on $\mathcal M_2$.

(iii) The polynomials $F^0_a$ do not involve $y$, so $X\times k^r$ is irreducible, its Jacobian determinant with respect to the dependent coordinates is that of $X$, and the tangent condition involves only $\eta_0$.
\end{proof}

By (ii), every tuple $f$ of $g$ polynomials in the span of $\mathcal M_3$ can be written uniquely as $f=\sum_\gamma y^\gamma f_\gamma$ with $f_\gamma$ in the span of $\mathcal M^0_{3-\abs\gamma}$.
We group the terms by the set of indices $i$ with $\gamma_i>0$, which we call the support of the term:
\begin{equation}\label{eq:PC1:supports}
f=f_\emptyset+\sum_if_{(i)}+\sum_{i<j}f_{(ij)}+\sum_{i<j<l}T_{ijl}\,y_iy_jy_l ,
\end{equation}
where $f_\emptyset$ is in the span of $\mathcal M^0_3$, the vectors $T_{ijl}$ are in $k^g$, and
\[
f_{(i)}=y_iC_i+y_i^2B_i+y_i^3A_i,\qquad f_{(ij)}=y_iy_j\bigl(B_{ij}+A_{iij}\,y_i+A_{ijj}\,y_j\bigr),
\]
with $C_i$ in the span of $\mathcal M^0_2$, $B_i$ and $B_{ij}$ in the span of $\mathcal M^0_1$, and $A_i$, $A_{iij}$, $A_{ijj}$ in $k^g$.
We call $f_\emptyset$ the core component of $f$, $f_{(i)}$ its $i$th axis component and $f_{(ij)}$ its pair component.

\begin{definition}\label{app:PC1:def7}
Let a core be given.
Standard nodes for it consist of a list $\mathcal T_0$ of $A_2$ points of $X$ at which the matrix of the values of the monomials of $\mathcal M^0_2$ is invertible, a list $\mathcal T_1=(\vartheta_0,\dots,\vartheta_{e_0})$ of $1+e_0$ points of $X$ at which the matrix of the values of $1,x_1,\dots,x_{e_0}$ is invertible, and a scalar $\alpha\in k$ with $\alpha\ne0,1$.
For $r\ge0$ the standard base points on $X\times k^r$ are the following points:
\begin{enumerate}[label=(\roman*)]
\item the core points $(t,0)$ for $t\in\mathcal T_0$;
\item for $1\le i\le r$, the points $(\vartheta_j,\mathbf u_i)$, $0\le j\le e_0$, and $(\vartheta_0,\alpha\mathbf u_i)$, which we call the points of the $i$th axis;
\item for $1\le i<j\le r$, the pair point $(\vartheta_0,\mathbf u_i+\mathbf u_j)$.
\end{enumerate}
\end{definition}

For the cores used below standard nodes exist.
The list $\mathcal T_1$ exists by (K3), and $\mathcal T_0$ exists because the monomials of $\mathcal M^0_2$ are linearly independent functions on $X$, by \cref{app:PC1:lem18} for the hyperboloids and by hypothesis in \cref{app:PC1:lem21}; in both cases independent rows of values can be chosen one point at a time.
We write $\Lambda^0_t$, for $t\in\mathcal T_0$, for the Lagrange polynomials of $\mathcal T_0$ in the span of $\mathcal M^0_2$, and $\lambda_0,\dots,\lambda_{e_0}$ for the Lagrange polynomials of $\mathcal T_1$ in the span of $\mathcal M^0_1$, so that $\lambda_j(\vartheta_{j'})=\delta_{jj'}$.
Since the constant $1$ is in the span of $\mathcal M^0_1$, we have $\sum_j\lambda_j=1$.

\begin{lemma}\label{app:PC1:lem15}
Let standard nodes be given and let $r\ge0$.
\begin{enumerate}[label=(\roman*)]
\item The number of standard base points is $n_0=1+e+D_e-c$, and the matrix of the values of the monomials of $\mathcal M_2$ at them is invertible.
\end{enumerate}
Let $\Lambda_v$ be the Lagrange polynomials of the standard base points in the span of $\mathcal M_2$.
\begin{enumerate}[label=(\roman*),resume]
\item For a core point $v=(t_v,0)$ and every $i$,
\[
\Lambda_v(x,s\mathbf u_i)=\Lambda^0_{t_v}(x)-s\sum_{j}\Lambda^0_{t_v}(\vartheta_j)\,\lambda_j(x)+(s^2-s)\,\frac{\Lambda^0_{t_v}(\vartheta_0)}{\alpha}
\]
as polynomials in $x$ and $s$; in particular $\Lambda_v(x,0)=\Lambda^0_{t_v}(x)$.
\item For a point $v$ of the $i$th axis, $\Lambda_v(x,s\mathbf u_{i'})=0$ for $i'\ne i$, and $\Lambda_v-y_iH_v$ is a linear combination of the monomials $y_jy_{j'}$, where
\[
H_v=\lambda_j+\frac{\delta_{j0}}{\alpha-1}\ \ \text{if }v=(\vartheta_j,\mathbf u_i),\qquad H_v=-\frac1{\alpha(\alpha-1)}\ \ \text{if }v=(\vartheta_0,\alpha\mathbf u_i).
\]
Moreover $\Lambda_v(x,s\mathbf u_i)=s\lambda_j(x)-\delta_{j0}\,s(s-1)/(\alpha-1)$ in the first case and $s(s-1)/(\alpha(\alpha-1))$ in the second.
\item For a pair point $v=(\vartheta_0,\mathbf u_i+\mathbf u_j)$, $\Lambda_v=y_iy_j$.
\end{enumerate}
In particular, for points $(x,s\mathbf u_i)$ of the $i$th axis piece $X\times k\mathbf u_i$, the values of $\Lambda_v$ at core points $v$ and at points $v$ of the $i$th axis do not depend on $r$, and the values of all other $\Lambda_v$ are zero.
\end{lemma}

\begin{proof}
(i) The count is $A_2+r(e_0+2)+\binom r2$, which equals $1+e+D_e-c$ because $D_e=D_{e_0}+re_0+\binom{r+1}2$.
By \cref{app:PC1:lem14}(ii) a polynomial $h$ in the span of $\mathcal M_2$ can be written
\[
h=h_\emptyset+\sum_i\bigl(y_ig_i+c_{ii}y_i^2\bigr)+\sum_{i<j}c_{ij}\,y_iy_j
\]
with $h_\emptyset$ in the span of $\mathcal M^0_2$, $g_i$ in the span of $\mathcal M^0_1$ and $c_{ij}\in k$.
The values of $h$ at the core points determine $h_\emptyset$.
Given $h_\emptyset$, the values at the points $(\vartheta_j,\mathbf u_i)$ are $h_\emptyset(\vartheta_j)+g_i(\vartheta_j)+c_{ii}$, and they determine $g_i+c_{ii}$.
The value at $(\vartheta_0,\alpha\mathbf u_i)$ is $h_\emptyset(\vartheta_0)+\alpha g_i(\vartheta_0)+\alpha^2c_{ii}$.
Subtracting $\alpha$ times the value of $g_i+c_{ii}$ at $\vartheta_0$ we obtain $\alpha(\alpha-1)c_{ii}$, which determines $c_{ii}$ and then $g_i$.
The values at the pair points determine the $c_{ij}$.
So the linear map from the span of $\mathcal M_2$ to $k^{n_0}$ given by the values at the base points is injective, and since both spaces have dimension $n_0$ it is bijective.

(ii)--(iv) The restriction of an element of the span of $\mathcal M_2$ to the subspace $y\in k\mathbf u_i$ lies in the span of $\mathcal M^0_2$, $s\,\mathcal M^0_1$ and $s^2$.
By the argument of (i), such a polynomial is determined by its values at the core points and at the points of the $i$th axis.
So each identity of (ii) and (iii) on the subspace $y\in k\mathbf u_i$ follows by checking values at these points.
For (ii), at a core point $(t,0)$ the right side is $\Lambda^0_{t_v}(t)$; at $(\vartheta_{j'},\mathbf u_i)$ it is $\Lambda^0_{t_v}(\vartheta_{j'})-\Lambda^0_{t_v}(\vartheta_{j'})=0$; and at $(\vartheta_0,\alpha\mathbf u_i)$ it is $\Lambda^0_{t_v}(\vartheta_0)-\alpha\Lambda^0_{t_v}(\vartheta_0)+(\alpha-1)\Lambda^0_{t_v}(\vartheta_0)=0$.
For (iii), the restriction of $\Lambda_v$ to $y\in k\mathbf u_{i'}$, $i'\ne i$, vanishes at the core points and at the points of the $i'$th axis, hence is zero.
Taking $s=0$ and the coefficients of $s$, this shows that $\Lambda_v$ has no term without $y$ and no term $y_{i'}g$ with $i'\ne i$.
On the subspace $y\in k\mathbf u_i$ the proposed restrictions take the value one at $v$ and zero at the other core points and points of the $i$th axis; for instance at $(\vartheta_0,\alpha\mathbf u_i)$ the first one gives $\alpha\delta_{j0}-\delta_{j0}\alpha(\alpha-1)/(\alpha-1)=0$.
Reading off the coefficient of $s$ gives $H_v$.
For (iv), $y_iy_j$ is in the span of $\mathcal M_2$ and takes the right values.
The last assertion follows from (ii), (iii), (iv) and from (iii) applied to the axes $i'\ne i$.
\end{proof}

For a configuration with two extra points we now isolate, for each support, the conditions of (W4) that see it.
In the next lemma $\varpi_v\in k^2$ are arbitrary vectors attached to the base points; in the applications they are the weights, or limits of rescaled weights.

\begin{lemma}\label{app:PC1:lem16}
Let standard nodes be given, let $r\ge0$, and let $\varpi_v\in k^2$ be vectors attached to the standard base points.
Let $f$ be a pair of polynomials in the span of $\mathcal M_3$ with the decomposition \eqref{eq:PC1:supports}, and suppose that $f(\xi_v)=0$ and $\varpi_v\cdot(\nabla f(\xi_v)\cdot\eta)=0$ for every standard base point $\xi_v$ and every vector $\eta$ tangent to $X\times k^r$ at $\xi_v$.
\begin{enumerate}[label=(\roman*)]
\item Suppose $f_\emptyset=0$, and fix $i$.
Then $\varphi=f_{(i)}$ vanishes at the points of the $i$th axis, $\varpi_v\cdot C_i(t_v)=0$ for the core points $v=(t_v,0)$, and $\varpi_v\cdot(\nabla\varphi(\xi_v)\cdot\eta)=0$ for the points $\xi_v$ of the $i$th axis and the vectors $\eta$ tangent to $X\times k\mathbf u_i$.
We call these conditions on $(C_i,B_i,A_i)$ the $i$th axis system.
\item Suppose moreover that all $f_{(i)}$ vanish, and fix $i\ne j$.
Then $\varphi=f_{(ij)}$ satisfies $\varpi_v\cdot\partial_{y_j}\varphi(\xi_v)=0$ at the points of the $i$th axis, $\varpi_v\cdot\partial_{y_i}\varphi(\xi_v)=0$ at the points of the $j$th axis, and $\varphi(\vartheta_0,\mathbf u_i+\mathbf u_j)=0$.
We call these conditions the pair system of $\{i,j\}$.
\item Suppose moreover that all $f_{(ij)}$ vanish, and fix $i<j<l$.
Then $\varpi_v\cdot T_{ijl}=0$ for the three pair points $v=(\vartheta_0,\mathbf u_i+\mathbf u_j)$, $(\vartheta_0,\mathbf u_i+\mathbf u_l)$, $(\vartheta_0,\mathbf u_j+\mathbf u_l)$.
\end{enumerate}
Consequently, if $f_\emptyset=0$ and every axis system and every pair system has only the zero solution, and if for every triple $i<j<l$ the three vectors of (iii) span $k^2$, then $f=0$.
\end{lemma}

\begin{proof}
(i) At a point $(t,s\mathbf u_i)$ every term of \eqref{eq:PC1:supports} other than $f_{(i)}$ contains a factor $y_{i'}$ with $i'\ne i$; here we use $f_\emptyset=0$.
Such a factor vanishes at the point, and it still vanishes after differentiation in a direction tangent to $X\times k\mathbf u_i$, since these directions do not move $y_{i'}$.
So the values and these derivatives of $f$ and of $f_{(i)}$ agree.
The vector $\mathbf u_i$ is tangent at a core point $(t,0)$, and $\partial_{y_i}f(t,0)=C_i(t)$: every other term either does not contain $y_i$ or contains, after differentiation by $y_i$, a factor $y_{i'}$ with $i'\ne i$ or a factor $y_i$.

(ii) At a point of the $i$th axis, differentiation by $y_j$ annihilates all terms that do not contain $y_j$, and leaves a factor $y_{l}$ with $l\ne i$ in every remaining term except $f_{(ij)}$; the axis components vanish by hypothesis.
At the pair point $(\vartheta_0,\mathbf u_i+\mathbf u_j)$ every term except $f_{(ij)}$ and the axis components contains a factor $y_l$ with $l\ne i,j$.

(iii) Now $f=\sum T_{i'j'l'}y_{i'}y_{j'}y_{l'}$.
Differentiation by $y_l$ at $\mathbf u_i+\mathbf u_j$ gives $T_{ijl}$, since $y_{i'}y_{j'}$ is nonzero there only for $\{i',j'\}=\{i,j\}$.
The three pair points of the triple give $\varpi_v\cdot T_{ijl}=0$ for the three vectors.

The last assertion follows by applying (i), (ii), (iii) in turn.
\end{proof}

The pair and triple conditions are settled by one argument for all cores.

\begin{lemma}\label{app:PC1:lem17}
In the situation of \cref{app:PC1:lem16}, fix $i\ne j$.
Suppose that at every point of the $i$th axis the vector $\varpi_v$ has the form $(w_v,0)$ with $w_v\ne0$, and that at every point of the $j$th axis it has the form $(0,w_v)$ with $w_v\ne0$.
Then the pair system of $\{i,j\}$ has only the zero solution.
\end{lemma}

\begin{proof}
Write $\varphi=y_iy_j(B+A\,y_i+A'\,y_j)$ and use an index $1$ or $2$ for the coordinates of vectors.
At the point $(\vartheta_{j'},\mathbf u_i)$ we have $\partial_{y_j}\varphi=B(\vartheta_{j'})+A$, and the condition gives $B_1(\vartheta_{j'})+A_1=0$ for $0\le j'\le e_0$.
Since $B_1+A_1$ is in the span of $\mathcal M^0_1$, which $\mathcal T_1$ interpolates, $B_1+A_1=0$.
At $(\vartheta_0,\alpha\mathbf u_i)$ we have $\partial_{y_j}\varphi=\alpha\bigl(B(\vartheta_0)+\alpha A\bigr)$, and the first coordinate is $\alpha(\alpha-1)A_1$.
So $A_1=0$ and then $B_1=0$.
The value at the pair point is $B(\vartheta_0)+A+A'$, whose first coordinate is now $A'_1$, so $A'_1=0$.
Exchanging the roles of $i$ and $j$ and of the two coordinates gives $B_2=A'_2=A_2=0$.
\end{proof}

We now come to the hyperboloids.
For $c\ge1$ let $X_c\subseteq k^{2c}$ be given by
\[
F^0_a=t_az_a-1\qquad(1\le a\le c),
\]
in the variables $t_1,\dots,t_c,z_1,\dots,z_c$.
Take $\mathcal Z_0=\{z_1,\dots,z_c\}$, $\mathcal P_0=\{t_1z_1,\dots,t_cz_c\}$, and let $\mathcal C_0$ consist of the monomials $xt_az_a$, where $x$ is a variable and $1\le a\le c$.
For an integer vector $\kappa\in\Z^c$ we write $t^\kappa=\prod_at_a^{\kappa_a}$ and $\abs{\kappa}=\sum_a\abs{\kappa_a}$.

\begin{lemma}\label{app:PC1:lem18}
These data form a core of embedding dimension $2c$ with $c$ relations over every algebraically closed field.
For $d\le3$ the monomials of $\mathcal M^0_d$ are the monomials of degree at most $d$ that are divisible by no $t_az_a$, and the rule $\prod_at_a^{\beta_a}z_a^{\beta'_a}\mapsto t^{\beta-\beta'}$ is a bijection from $\mathcal M^0_d$ onto the set of Laurent monomials $t^\kappa$ with $\abs\kappa\le d$.
The restriction of a monomial of $\mathcal M^0_d$ to $X_c$ is the corresponding Laurent monomial, if $X_c$ is identified with the torus $(k^\times)^c$ by the coordinates $t$.
In particular a polynomial in the span of $\mathcal M^0_d$ that vanishes on $X_c$ is zero.
\end{lemma}

\begin{proof}
The map $t\mapsto(t,t^{-1})$ identifies the torus with $X_c$, which is therefore irreducible, and the Jacobian determinant with respect to $z$ is $t_1\cdots t_c$, which does not vanish on $X_c$.
The leading forms are the pivots themselves, so the pivot matrix is the identity.
The consequences $xt_az_a$ are distinct monomials, since a cubic monomial divisible by $t_az_a$ and by $t_bz_b$ with $a\ne b$ would have degree four; so the consequence matrix at $\mathcal C_0$ is the identity as well.
Laurent monomials are linearly independent functions on the torus over an infinite field, which gives (K3) and the last assertion once the bijection is established.
A monomial of degree at most three that is divisible by $t_az_a$ is $t_az_a$ or $xt_az_a$, so $\mathcal M^0_d$ consists of the monomials of degree at most $d$ divisible by no $t_az_a$.
For such a monomial at most one of $\beta_a,\beta'_a$ is positive for each $a$, so $\kappa=\beta-\beta'$ determines $\beta$ and $\beta'$, and $\abs\kappa$ is the degree.
On $X_c$ we have $z_a=t_a^{-1}$.
\end{proof}

On $X_c\times k^r$ the tangent vectors at a point are determined by their components in the free coordinates $t_1,\dots,t_c,y_1,\dots,y_r$, which are arbitrary.
For a polynomial in the span of $\mathcal M_3$ and such a tangent vector, the derivative is the derivative of the restricted function, a Laurent polynomial in $t$ and a polynomial in $y$, by the chain rule.
In the arguments below we identify the core component of a polynomial with its restriction to $X_c$, which is legitimate by \cref{app:PC1:lem18}.

\begin{proposition}\label{app:PC1:prop4}
Let $k$ be an algebraically closed field and $e\ge2$.
There is a witness for $(e,1,2)$ over $k$ whose points lie on $X_1\times k^{e-2}$.
\end{proposition}

The core $X_1$ is the hyperbola $tz=1$, and its Laurent polynomials of radius at most $d$ are the combinations of $t^{-d},\dots,t^d$.
So $A_2=5$, and the standard nodes consist of five distinct nonzero values of $t$ and three further values; we take the latter among the former.
The proof follows the steps of \cref{app:PC1:lem16}, and each step is a computation with explicit weights.

\begin{proof}
Put $r=e-2$.
Choose five distinct values $\mathcal T_0\subseteq k^\times$, three distinct values $\vartheta_0,\vartheta_1,\vartheta_2$ in $\mathcal T_0$ and $\alpha\ne0,1$.
A Laurent polynomial of radius $d$ is $t^{-d}$ times a polynomial of degree at most $2d$, so it is determined by its values at $2d+1$ distinct nonzero points.
Hence $\mathcal T_0$ and $\mathcal T_1=(\vartheta_0,\vartheta_1,\vartheta_2)$ are standard nodes.
By \cref{app:PC1:lem14,app:PC1:lem15,app:PC1:lem18}, for all extra points $b_1,b_2\in X_1\times k^r$ the standard base points and $b_1,b_2$ satisfy (W1), (W2) and (W3) for the pivot choice $(\mathcal P,\mathcal C)$, with $\mathcal P=\{tz\}$.
It remains to find $b_1,b_2$ for which (W4) holds.
The weights $\omega_v=-(\Lambda_v(b_1),\Lambda_v(b_2))$ are regular functions of $(b_1,b_2)\in(X_1\times k^r)^2$, an irreducible variety.

If $r=0$, choose $b_1,b_2$ with distinct values of $t$ outside $\mathcal T_0$.
A pair $f$ in the span of $\mathcal M_3$ that vanishes at the seven points restricts to Laurent polynomials of radius three with seven distinct zeros, so it is zero by \cref{app:PC1:lem18}.

Let $r\ge1$.
We show that each of the following conditions holds on a nonempty open subset of $(X_1\times k^r)^2$.
Their intersection is then not empty, and for $(b_1,b_2)$ in it the conditions (a) and (b) of (W4) force $f=0$: the first condition gives $f_\emptyset=0$, and \cref{app:PC1:lem16} gives the rest.
Each condition says that a linear system whose matrix depends regularly on $(b_1,b_2)$ has only the zero solution, so it holds on an open subset, and we only have to exhibit one point where it holds.

The core condition: if $f$ satisfies (a) and (b) at the five core points, then $f_\emptyset=0$.
At a core point $(u,0)$ the value of $f$ is $f_\emptyset(u)$, and its derivative in the direction of $t$ is $f'_\emptyset(u)$.
So the vanishing of the values gives $f_\emptyset=t^{-3}\prod_{u\in\mathcal T_0}(t-u)\,(Gt+G')$ with $G,G'\in k^2$, and the derivative at $u\in\mathcal T_0$ is $u^{-3}\prod_{u'\ne u}(u-u')(Gu+G')$, a nonzero scalar times $Gu+G'$.
Take $b_1=(t_1,0)$ with $t_1\notin\mathcal T_0$, and $b_2=(\vartheta_1,s\mathbf u_1)$ with $s\ne0,1$.
By \cref{app:PC1:lem15}(ii), $\Lambda_{(u,0)}(b_1)=\Lambda^0_u(t_1)$, which is not zero because $t^2\Lambda^0_u$ is a nonzero polynomial of degree at most four with the four zeros $\mathcal T_0\setminus\{u\}$.
Since $\mathcal T_1\subseteq\mathcal T_0$ we have $\Lambda^0_u(\vartheta_j)=\delta_{u\vartheta_j}$ and $\sum_j\Lambda^0_u(\vartheta_j)\lambda_j(\vartheta_1)=\delta_{u\vartheta_1}$, so \cref{app:PC1:lem15}(ii) gives
\[
\Lambda_{(u,0)}(b_2)=(1-s)\,\delta_{u\vartheta_1}+(s^2-s)\,\frac{\delta_{u\vartheta_0}}{\alpha} .
\]
At the three points $u\notin\{\vartheta_0,\vartheta_1\}$ the weight has first coordinate nonzero and second coordinate zero, so the first coordinate of $Gu+G'$ vanishes at three points, and $G_1=G'_1=0$.
At $u=\vartheta_0$ and $u=\vartheta_1$ the second coordinate of the weight is not zero, so $G_2\vartheta_0+G'_2=G_2\vartheta_1+G'_2=0$, and $G_2=G'_2=0$.

The $i$th axis condition: the $i$th axis system of \cref{app:PC1:lem16} for the weights $\omega_v$ has only the zero solution.
Take $b_1=(t_1,0)$ with $t_1\notin\mathcal T_0$, and $b_2$ a point of $X_1\times k\mathbf u_i$ at which the three polynomials $\Lambda_v$, $v=(\vartheta_j,\mathbf u_i)$, do not vanish.
Such a point exists, because these polynomials do not vanish identically on the irreducible variety $X_1\times k\mathbf u_i$; each takes the value one at its own point.
By \cref{app:PC1:lem15}(iii), $\Lambda_v(b_1)=0$ for every point $v$ of the $i$th axis.
So at the three points $(\vartheta_j,\mathbf u_i)$ the weights have first coordinate zero and second coordinate nonzero, and at the core points the first coordinate is $-\Lambda^0_u(t_1)\ne0$.
Let $(C,B,A)$ solve the axis system, and write $\varphi=yC+y^2B+y^3A$ on $X_1\times k\mathbf u_i$, with $y=y_i$.
Consider first the second coordinates, and write $C,B,A$ for them.
At the three points $(\vartheta_j,1)$ the value of $\varphi$, its derivative in $y$ and its derivative in $t$ vanish:
\[
C+B+A=0,\qquad C+2B+3A=0,\qquad C'+B'=0\qquad\text{at }t=\vartheta_0,\vartheta_1,\vartheta_2 .
\]
The difference of the first two equations shows that $B+2A$, a Laurent polynomial of radius one, vanishes at three points, so $B=-2A$ is constant.
Then $C=A$ at the three points, and $C'=0$ there.
So $C-A$, of radius two, has three double zeros, and $t^2(C-A)$, a polynomial of degree at most four, is zero.
Thus $\varphi=A\,y(y-1)^2$, and its value at $(\vartheta_0,\alpha)$ is $A\alpha(\alpha-1)^2$, which forces $A=0$, and then $B=C=0$.
No division by two or by three occurs.
For the first coordinates, the condition at the core points is $\omega_v\cdot C(u)=0$; since the second coordinate of $C$ vanishes and the first coordinate of $\omega_v$ does not, the first coordinate of $C$ vanishes at five points, so it is zero.
Then the values at $(\vartheta_j,1)$ give $B_1+A_1=0$ at three points, so $B_1=-A_1$, and the value at $(\vartheta_0,\alpha)$ gives $\alpha^2B_1+\alpha^3A_1=\alpha^2(\alpha-1)A_1=0$.
So $A_1=B_1=0$.

The pair condition for $\{i,j\}$: the pair system has only the zero solution.
Take $b_1$ on $X_1\times k\mathbf u_i$ and $b_2$ on $X_1\times k\mathbf u_j$ such that $\Lambda_v(b_1)\ne0$ for the points $v$ of the $i$th axis and $\Lambda_v(b_2)\ne0$ for the points $v$ of the $j$th axis.
By \cref{app:PC1:lem15}(iii), $\Lambda_v(b_2)=0$ for the points of the $i$th axis and $\Lambda_v(b_1)=0$ for the points of the $j$th axis.
\Cref{app:PC1:lem17} applies.

The triple condition for $i<j<l$: two of the weights at the pair points of the triple are linearly independent.
At $b_1=(\vartheta_0,\mathbf u_i+\mathbf u_j)$ and $b_2=(\vartheta_0,\mathbf u_i+\mathbf u_l)$ these two weights are $-(1,0)$ and $-(0,1)$, by \cref{app:PC1:lem15}(iv).
\end{proof}

For two relations the core is $X_2$, the torus of dimension two, and $A_2=13$.
The core condition and the axis condition are now not proved by hand.
They are finite statements about two matrices, and they are established by exact computation.

\begin{lemma}\label{app:PC1:lem19}
Let $k$ be an algebraically closed field.
\begin{enumerate}[label=(\roman*)]
\item There are a list $\mathcal T_0$ of $13$ points of $X_2$ at which the monomials of $\mathcal M^0_2$ have an invertible matrix of values, and two points $b_1,b_2\in X_2$, with the following property.
Put $\omega_t=-(\Lambda^0_t(b_1),\Lambda^0_t(b_2))$ for $t\in\mathcal T_0$.
If a pair $f$ in the span of $\mathcal M^0_3$ satisfies $f(t)=0$ and $\omega_t\cdot(\nabla f(t)\cdot\eta)=0$ for all $t\in\mathcal T_0$ and all tangent vectors $\eta$ at $t$, then $f=0$.
\item There are standard nodes $(\mathcal T_0,\mathcal T_1,\alpha)$ for $X_2$ and two points $b_1,b_2\in X_2\times k$ such that the first axis system on $X_2\times k$, for the weights $\omega_v=-(\Lambda_v(b_1),\Lambda_v(b_2))$ of the standard base points, has only the zero solution.
\end{enumerate}
\end{lemma}

In terms of matrices, (i) says that a matrix with $50$ rows and $52$ columns has rank $50$.
Its rows are indexed by the pairs $(s,\kappa)$, where $s\in\{1,2\}$ is a component and $t^\kappa$ is a Laurent monomial of radius at most three, of which there are $25$.
Its columns are the two values and the two weighted derivatives, in the directions of $t_1$ and $t_2$, at each of the $13$ points.
In (ii) the unknowns are $(C,B,A)$ with $C$ of radius two, $B$ of radius one and $A$ constant, so there are $2(13+5+1)=38$ rows.
The columns are the two values at each of the six points of the axis, the weighted derivatives in $y$ at the $13$ core points, and the weighted derivatives in $t_1$, $t_2$ and $y$ at the six points of the axis, $43$ columns in all.

\begin{proof}
The proof is an exact computation, described in \cref{app:PC1:rem1}.
For each of the two statements there are three configurations with integer coordinates.
For each configuration a square submatrix of full size of the matrix over $\Q$ has nonzero determinant, and the computation produces a positive integer $\beta$ such that the configuration reduces modulo every prime $p\nmid\beta$ to a configuration over $\F_p$ with the property in question.
The greatest common divisors of the three integers $\beta$ are
\[
2^{124}\,3^{86}\,5^{41}\,7^{33}\quad\text{for (i)},\qquad 2^{86}\,3^{43}\,5^{25}\,7^{15}\quad\text{for (ii)}.
\]
So every characteristic other than $2,3,5,7$ is covered by one of the rational configurations, and characteristic zero by any of them.
For each $p\in\{2,3,5,7\}$ and each statement there is a configuration over the finite field with $32$, $27$, $25$ or $49$ elements, respectively, at which the rank is $50$, respectively $38$, by exact elimination over that field.
These fields are contained in the algebraic closure of $\F_p$.
\end{proof}

\begin{remark}\label{app:PC1:rem1}
The data of \cref{app:PC1:lem19} are in the file
\begin{itemize}
\item \texttt{continuation\_round15\_two\_top\_two\_quadric\_certificates.json}
\end{itemize}
in the directory \texttt{29\_round15\_two\_top\_two\_quadric\_sources} of the supplementary archive.
For each rational configuration the file gives the torus coordinates of the $13$ core points, of the five points of $\mathcal T_1$ and of the two extra points, and the scalar $\alpha$; for (ii) the extra points have a third coordinate, their coordinate on the axis.
All coordinates are small integers.
It also gives the chosen columns, the exact determinant of the selected square submatrix after each row has been multiplied by the least common denominator of its entries, and the integer $\beta$.
The integer $\beta$ is the absolute value of this determinant times the least common multiple of all denominators of the entries of the matrix and of the inverse of the matrix of values of $\mathcal M^0_2$ at the core points, of the torus coordinates, and of $\alpha$ and $\alpha-1$.
If $p\nmid\beta$, all these numbers are $p$-integral, the torus coordinates and $\alpha,\alpha-1$ are units modulo $p$, the matrix of values at the core points stays invertible modulo $p$, and the selected minor stays nonzero.
The file further lists the two greatest common divisors with their factorizations, and for each $p\in\{2,3,5,7\}$ and each statement a configuration over $\F_p[X]/(\varpi(X))$ for the stated irreducible polynomial $\varpi$, whose elements are encoded by the integers $\sum_ic_ip^i$ for $\sum_ic_iX^i$, together with its rank.
The archive also contains a verification program which, as documented there, recomputes all matrices, determinants, greatest common divisors and factorizations, and the finite field ranks, in exact arithmetic.
The computation establishes the two statements of \cref{app:PC1:lem19} and nothing more; the passage to all $r$ is the argument of \cref{app:PC1:prop5}.
\end{remark}

\begin{proposition}\label{app:PC1:prop5}
Let $k$ be an algebraically closed field and $e\ge4$.
There is a witness for $(e,2,2)$ over $k$ whose points lie on $X_2\times k^{e-4}$.
\end{proposition}

\begin{proof}
Put $r=e-4$.
Let $\Pi$ be the set of tuples $(\mathcal T_0,\mathcal T_1,\alpha,b_1,b_2)$ of standard nodes for $X_2$ and two points of $X_2\times k^r$.
It is an open subset of a product of copies of $X_2$, of $X_2\times k^r$ and of $k$, defined by the invertibility of two matrices of values and by $\alpha\ne0,1$, and it is irreducible.
It is not empty, by \cref{app:PC1:lem19}.
For every point of $\Pi$, (W1), (W2), (W3) hold for the standard base points and the extra points $b_1,b_2$, by \cref{app:PC1:lem14,app:PC1:lem15,app:PC1:lem18}.
The Lagrange polynomials, and hence the weights, are regular functions on $\Pi$.
As in the proof of \cref{app:PC1:prop4} it suffices to show that each of the following conditions holds at some point of $\Pi$.

The core condition: if $f$ satisfies (a) and (b) at the $13$ core points, then $f_\emptyset=0$.
At a core point $(t,0)$ the value of $f$ and its derivatives in directions tangent to $X_2\times\{0\}$ are those of $f_\emptyset$.
Take $\mathcal T_0,b_1,b_2$ as in \cref{app:PC1:lem19}(i), with $b_s$ placed in $X_2\times\{0\}$, and any $\mathcal T_1,\alpha$.
By \cref{app:PC1:lem15}(ii) the weights at the core points are those of \cref{app:PC1:lem19}(i), which gives the condition.

The $i$th axis condition: the $i$th axis system has only the zero solution.
Take the standard nodes and the points of \cref{app:PC1:lem19}(ii), with the extra points placed on $X_2\times k\mathbf u_i$.
By the last assertion of \cref{app:PC1:lem15}, the weights at the core points and at the points of the $i$th axis are those of the configuration on $X_2\times k$, and the $i$th axis system only involves these weights.
So it has only the zero solution.

The pair and triple conditions hold as in the proof of \cref{app:PC1:prop4}, with \cref{app:PC1:lem17} and \cref{app:PC1:lem15}(iii), (iv).

At a point of $\Pi$ where all conditions hold, \cref{app:PC1:lem16} shows that (a) and (b) of (W4) at the base points force $f=0$.
\end{proof}

\subsubsection{Three to six quadratic relations}\label{sec:app:PC1:ext}

For $c\ge3$ two changes are needed.
Firstly, the core condition can no longer be met with the base points of the core alone, and it has to use the values and the derivatives at the two extra points as well.
If the extra points lie on the core, their weights are standard basis vectors, and the derivatives there in the directions of the free coordinates $y$ see all axis components, so the elimination of \cref{app:PC1:lem16} breaks down.
We therefore let the extra points move towards the core along lines, $b_s=(t_s,\epsilon z_s)$, and we pass to the limit $\epsilon\to0$ after dividing the conditions at the points of the axes by $\epsilon$ and those at the pair points by $\epsilon^2$.
In the limit the conditions separate again.
Secondly, for $c=5$ and $c=6$ the number of values and weighted derivatives at the $A_2+2$ points of the core is smaller than the number of unknowns, as we explain below.
The missing conditions are the conditions (c) of (W4), which come from varying the constant and linear coefficients of the quadrics.

Let a core be given, with $g=2$.
For standard nodes $(\mathcal T_0,\mathcal T_1,\alpha)$ and points $t_1,t_2\in X$ put
\[
\omega^0_t=-\bigl(\Lambda^0_t(t_1),\Lambda^0_t(t_2)\bigr)\quad(t\in\mathcal T_0),\qquad \omega^0_{t_s}=\mathbf e_s\quad(s=1,2),
\]
where $t_s$ is regarded as an additional label even if it coincides with a point of $\mathcal T_0$.
For a point $t\in X$, an index $a\le c$ and $u\in\mathcal M^0_1$, let $\partial_{a,u}t\in k^{e_0}$ be the vector defined by \eqref{eq:PC1:displacement} for the polynomials $F^0_b$ of the core.

\begin{definition}\label{app:PC1:def8}
The core system for $(\mathcal T_0,t_1,t_2)$ consists of the following conditions on a pair $f$ in the span of $\mathcal M^0_3$: $f(t)=0$ and $\omega^0_t\cdot(\nabla f(t)\cdot\eta)=0$ for all labels $t\in\mathcal T_0\cup\{t_1,t_2\}$ and all vectors $\eta$ tangent to $X$ at $t$.
The augmented core system consists of these conditions and of the conditions
\[
\sum_{t\in\mathcal T_0\cup\{t_1,t_2\}}\omega^0_t\cdot\bigl(\nabla f(t)\cdot\partial_{a,u}t\bigr)=0\qquad(1\le a\le c,\ u\in\mathcal M^0_1).
\]
For standard nodes, points $t_1,t_2\in X$ and scalars $\zeta_1,\zeta_2\in k$, the limiting axis system is the first axis system of \cref{app:PC1:lem16} on $X\times k$ for the vectors
\[
\varpi_v=\omega^0_{t_v}\ \ \text{at the core points }v=(t_v,0),\qquad \varpi_v=-\bigl(\zeta_1H_v(t_1),\zeta_2H_v(t_2)\bigr)\ \ \text{at the points of the axis},
\]
with $H_v$ as in \cref{app:PC1:lem15}(iii).
\end{definition}

The next lemma is the extension from the core to all embedding dimensions.
It allows the core condition and the axis condition to be verified at different standard nodes.

\begin{lemma}\label{app:PC1:lem20}
Let a core of embedding dimension $e_0$ with $c$ relations be given over an algebraically closed field $k$.
Suppose that there are standard nodes and points $t_1,t_2\in X$ for which the core system, or the augmented core system, has only the zero solution.
Suppose further that there are standard nodes, points $t_1,t_2\in X$ and scalars $\zeta_1,\zeta_2$ for which the limiting axis system has only the zero solution.
Then for every $r\ge0$ there is a witness for $(e_0+r,c,2)$ over $k$ whose points lie on $X\times k^r$.
\end{lemma}

\begin{proof}
Let $\Pi$ be the set of tuples $\pi=(\mathcal T_0,\mathcal T_1,\alpha,t_1,t_2,z_1,z_2)$ of standard nodes, points $t_1,t_2\in X$ and vectors $z_1,z_2\in k^r$.
As in the proof of \cref{app:PC1:prop5}, $\Pi$ is an irreducible variety and the Lagrange polynomials are regular functions on it.
For $\pi\in\Pi$ and $\epsilon\in k$ let $K_\pi(\epsilon)$ be the configuration formed by the standard base points on $X\times k^r$ and the extra points $b_s=(t_s,\epsilon z_s)$, with $\Omega$ the identity.
It satisfies (W1), (W2) and (W3) for every $\epsilon$, by \cref{app:PC1:lem14,app:PC1:lem15}.
Its weights $\omega_v(\epsilon)=-(\Lambda_v(t_1,\epsilon z_1),\Lambda_v(t_2,\epsilon z_2))$ are polynomials in $\epsilon$.
By \cref{app:PC1:lem15},
\begin{equation}\label{eq:PC1:limitweights}
\begin{aligned}
\omega_v(\epsilon)&=\omega^0_{t_v}+O(\epsilon)&&\text{at a core point }v=(t_v,0),\\
\omega_v(\epsilon)&=-\epsilon\bigl(z_{1,i}H_v(t_1),\,z_{2,i}H_v(t_2)\bigr)+O(\epsilon^2)&&\text{at a point }v\text{ of the }i\text{th axis},\\
\omega_v(\epsilon)&=-\epsilon^2\bigl(z_{1,i}z_{1,j},\,z_{2,i}z_{2,j}\bigr)&&\text{at the pair point of }\{i,j\},
\end{aligned}
\end{equation}
where $O(\epsilon^m)$ stands for a polynomial in $\epsilon$ divisible by $\epsilon^m$.

Consider the linear map $N_\pi(\epsilon)$ that sends a pair $f$ in the span of $\mathcal M_3$ to the following list of numbers: the values of $f$ at all labels; the numbers $\omega_v(\epsilon)\cdot(\nabla f(\xi_v)\cdot\eta)$ at the core points and at the two extra points, for $\eta$ in a fixed basis of the tangent space; the same numbers divided by $\epsilon$ at the points of the axes and divided by $\epsilon^2$ at the pair points; and, in the augmented case, the sums $\sum_v\omega_v(\epsilon)\cdot(\nabla f(\xi_v)\cdot\partial_{a,u}\xi_v)$ over all labels, for $u\in\mathcal M^0_1$.
The tangent space at $b_s$ is the same for all $\epsilon$, by \cref{app:PC1:lem14}(iii), and for $u\in\mathcal M^0_1$ the vector $\partial_{a,u}\xi$ at a point $\xi=(t,y)$ is $(\partial_{a,u}t,0)$, since the $F^0_b$ and $u$ involve only $x$.
By \eqref{eq:PC1:limitweights} the matrix of $N_\pi(\epsilon)$ has entries that are polynomials in $\epsilon$.
For $\epsilon\ne0$ an element of its kernel satisfies the conditions (a) and (b), and some of the conditions (c), of (W4) for $K_\pi(\epsilon)$; and if the kernel is zero, so is the set of tuples that satisfy all conditions of (W4).
If $N_\pi(0)$ is injective, some minor of maximal size of its matrix is a polynomial in $\epsilon$ that does not vanish at $0$, so $N_\pi(\epsilon)$ is injective for all but finitely many $\epsilon$, and $K_\pi(\epsilon)$ is a witness for such an $\epsilon\ne0$.

It remains to find $\pi$ with $N_\pi(0)$ injective.
At $\epsilon=0$ the extra points are $(t_s,0)$, the weights at the core points and the extra points are $\omega^0_t$, the rescaled weights at the points of the $i$th axis are $-(z_{1,i}H_v(t_1),z_{2,i}H_v(t_2))$, and those at the pair points are $-(z_{1,i}z_{1,j},z_{2,i}z_{2,j})$.
In the sums the terms of the points of the axes and of the pair points vanish at $\epsilon=0$.
Let $f$ be in the kernel of $N_\pi(0)$, with the decomposition \eqref{eq:PC1:supports}.

Firstly, the values at the core points and at $(t_s,0)$, the derivatives there in directions of the form $(\eta_0,0)$ with $\eta_0\in k^{e_0}$, which include the tangent directions of the core system and the vectors $\partial_{a,u}$, and hence the sums, see only $f_\emptyset$: every other term of \eqref{eq:PC1:supports} contains a factor $y_i$, which vanishes at these points and after differentiation in these directions.
So $f_\emptyset$ lies in the kernel of the core system, or of the augmented core system, for $(\mathcal T_0,t_1,t_2)$.
The set of $\pi$ for which this system has only the zero solution is open in $\Pi$, and it is not empty by hypothesis; the remaining entries of $\pi$ can be chosen freely.

Secondly, if $f_\emptyset=0$, then $f$ satisfies the hypotheses of \cref{app:PC1:lem16} for the rescaled weights at $\epsilon=0$.
By the last assertion of \cref{app:PC1:lem15}, the $i$th axis system for these vectors is the limiting axis system for $(\mathcal T_0,\mathcal T_1,\alpha,t_1,t_2)$ and $\zeta_s=z_{s,i}$.
The set of $\pi$ for which it has only the zero solution is open, and it is not empty by hypothesis: take the standard nodes and the points of the hypothesis, and $z_{s,i}=\zeta_s$.

Thirdly, for $i\ne j$ the pair system has only the zero solution if $z_{1,i}\ne0$, $z_{2,i}=0$, $z_{1,j}=0$, $z_{2,j}\ne0$ and $H_v(t_s)\ne0$ for all points $v$ of the axes, by \cref{app:PC1:lem17}.
Each $H_v$ is a function on $X$ that does not vanish identically: $H_v(\vartheta_j)=1$ for $v=(\vartheta_j,\mathbf u_i)$ with $j\ne0$, $H_v(\vartheta_1)=1/(\alpha-1)$ for $j=0$, and the last $H_v$ is a nonzero constant.
So this set of $\pi$ is open and not empty.

Fourthly, for $i<j<l$ the choice $z_{1,i}=z_{2,i}=z_{1,j}=z_{2,l}=1$ and $z_{2,j}=z_{1,l}=0$ makes the rescaled weights at the pair points of $\{i,j\}$ and $\{i,l\}$ equal to $-(1,0)$ and $-(0,1)$.

The intersection of these finitely many nonempty open subsets of $\Pi$ is not empty.
At a point $\pi$ in it, \cref{app:PC1:lem16} shows that $N_\pi(0)$ is injective.
\end{proof}

We now explain why the augmented core system is needed for $c=5,6$.
On the hyperboloid $X_c$ we have $\abs{\mathcal M^0_2}=A_2$ and $\abs{\mathcal M^0_3}$ equal to the numbers of Laurent monomials $t^\kappa$ with $\abs\kappa\le2$ and $\abs\kappa\le3$.
For $c=5$ these are $61$ and $231$, so the core system has $462$ unknowns.
It has two values and five weighted derivatives at each of $63$ labels, that is $441$ conditions, too few for a trivial kernel.
For $c=6$ the numbers are $85$, $377$ and $754$ unknowns against $87\cdot8=696$ conditions.
The augmented core system adds $c(2c+1)$ conditions, $55$ and $78$ respectively.
In the augmented conditions the vector $\partial_{a,u}t$ on $X_c$ has all coordinates zero except $-u(t)/t_a$ in the coordinate $z_a$.
Indeed, varying the coefficient of $u$ in $t_az_a-1$ moves $z_a$ by $-u/t_a$.
A monomial of $\mathcal M^0_3$ whose Laurent monomial is $t^\kappa$ contains $z_a$ with exponent $-\kappa_a$ if $\kappa_a<0$ and does not contain it otherwise.
Since $z_a=t_a^{-1}$ on $X_c$, its derivative in the direction $\partial_{a,u}t$ is
\[
\kappa_a\,u(t)\,t^\kappa\ \ \text{if }\kappa_a<0,\qquad 0\ \ \text{if }\kappa_a\ge0 .
\]
So the augmented condition for $(a,u)$ applied to the pair $t^\kappa\mathbf e_s$ is $\kappa_a\sum_t\omega^0_{t,s}\,u(t)\,t^\kappa$, a sum over the $A_2+2$ labels, when $\kappa_a<0$, and zero otherwise.
This involves no division by the characteristic.

For $c=4$ in characteristic two we use a different core.
Let $q_1,\dots,q_4$ be polynomials of degree at most two in $t_1,\dots,t_4$, and let $X$ be given by $F^0_i=z_i-q_i(t)$, $1\le i\le4$, in the variables $t_1,\dots,t_4,z_1,\dots,z_4$, with dependent coordinates $z_1,\dots,z_4$.
The map $t\mapsto(t,q(t))$ identifies $k^4$ with $X$, so $X$ is irreducible, and the Jacobian matrix with respect to $z$ is the identity.
The leading form of $F^0_i$ is minus the part of degree two of $q_i$.

\begin{lemma}\label{app:PC1:lem21}
In the situation just described, let $\mathcal L$ be a set of $41$ monomials of degree at most two in the eight variables, containing $1$ and the eight variables, and let $\mathcal B$ be a set of $129$ monomials of degree at most three that contains $\mathcal L$.
Let $\mathcal P_0$ be the set of the monomials of degree two outside $\mathcal L$ and $\mathcal C_0$ the set of the monomials of degree three outside $\mathcal B$.
Suppose that the $32$ cubic forms $x_jF^{0,(2)}_i$ are linearly independent, that $\mathcal L$ has an invertible matrix of values at some $41$ points of $X$, and that the core system for some list $\mathcal T_0$ of $41$ points of $X$ at which $\mathcal L$ has an invertible matrix of values and some $t_1,t_2\in X$, formed with the polynomials in the span of $\mathcal B$, has only the zero solution.
Then $(F^0,\mathcal Z_0,\mathcal P_0,\mathcal C_0)$ is a core of embedding dimension eight with four relations, $\mathcal M^0_2=\mathcal L$ and $\mathcal M^0_3=\mathcal B$.
\end{lemma}

\begin{proof}
There are $45$ monomials of degree at most two and $120$ of degree three, so $\mathcal P_0$ has four elements and $\mathcal C_0$ has $32$, and by definition $\mathcal M^0_2=\mathcal L$ and $\mathcal M^0_3=\mathcal B$.
Condition (K1) was shown above.
No nonzero element of the span of $\mathcal L$ vanishes on $X$, because $\mathcal L$ has an invertible matrix of values at points of $X$; this gives (K3).
No nonzero element $h$ of the span of $\mathcal B$ vanishes on $X$: otherwise the pair $(h,0)$ would vanish at all points of $X$ together with its derivatives in all tangent directions, and would be a nonzero solution of the core system.
The four polynomials $F^0_i$ are linearly independent relations among the $45$ monomials of degree at most two on $X$, so the restrictions of these monomials span a space of dimension at most $41$.
Since $\mathcal L$ is independent on $X$, every polynomial of degree at most two agrees on $X$ with a unique element of the span of $\mathcal L$.

Suppose the pivot minor were zero.
Then a nonzero combination $G=\sum_ic_iF^0_i$ would have leading form with zero coefficients at $\mathcal P_0$.
All other monomials of $G$ lie in $\mathcal L$, and $G\ne0$ because its part $\sum_ic_iz_i$ is not zero.
So $G$ is a nonzero element of the span of $\mathcal L$ that vanishes on $X$, a contradiction.
Suppose the consequence minor were zero.
Then a nonzero combination $H=\sum_{j,i}c_{ji}\,x_jF^{0,(2)}_i$ would have zero coefficients at $\mathcal C_0$, and $H\ne0$ by the linear independence of the $32$ forms.
The polynomial $\sum_{j,i}c_{ji}\,x_jF^0_i$ vanishes on $X$ and equals $H$ plus a polynomial of degree at most two, which agrees on $X$ with an element $h$ of the span of $\mathcal L$.
So $H+h$ is a nonzero element of the span of $\mathcal B$ that vanishes on $X$, a contradiction.
This proves (K2).
\end{proof}

The witnesses for three to six relations are now obtained from exact computations of the kind described in \cref{app:PC1:rem1}.

\begin{lemma}\label{app:PC1:lem22}
Let $k$ be an algebraically closed field and $3\le c\le6$.
There is a core of embedding dimension $2c$ with $c$ relations over $k$ that satisfies the hypotheses of \cref{app:PC1:lem20}, with the core system for $c=3,4$ and the augmented core system for $c=5,6$.
The core is the hyperboloid $X_c$, except when $c=4$ and $k$ has characteristic two; in that case it is a core as in \cref{app:PC1:lem21} for explicit polynomials $q_1,\dots,q_4$ over the field with $32$ elements.
\end{lemma}

The matrices have the following sizes, rows times columns; the rows are indexed by the unknowns.
\begin{center}
\begin{tabular}{@{}lcccc@{}}
\toprule
$c$ & $3$ & $4$ & $5$ & $6$\\
\midrule
core system & $126\times135$ & $258\times258$ & $462\times496$ & $754\times774$\\
limiting axis system & $66\times73$ & $102\times111$ & $146\times157$ & $198\times211$\\
\bottomrule
\end{tabular}
\end{center}
For $c=5,6$ the first row refers to the augmented core system.

\begin{proof}
For each $c$ and each of the two systems there are two configurations with integer coordinates on $X_c$: standard nodes, two points $t_1,t_2$, and for the limiting axis system two scalars $\zeta_1,\zeta_2$.
As in the proof of \cref{app:PC1:lem19}, a square submatrix of full size of the matrix over $\Q$ is selected, its columns are freed of denominators and divided by their integer contents, its rows are divided by their contents, and the determinant of the resulting integer matrix is computed exactly.
This yields a positive integer $\beta$ for each configuration, which collects the determinant, all scaling factors and contents, the denominators of the entries of the matrix and of the inverse of the matrix of values at the core points, the torus coordinates, and $\alpha$ and $\alpha-1$.
Modulo every prime $p\nmid\beta$ the configuration reduces to one over $\F_p$ with the required property.
The greatest common divisors of the two integers $\beta$ are as follows.
\begin{center}
\begin{tabular}{@{}lll@{}}
\toprule
$c$ & core system & limiting axis system\\
\midrule
$3$ & $2^{312}\,3^{109}\,5^{67}\,7^{55}$ & $2^{95}\,3^{60}\,5^{30}\,7^{5}\,11$\\
$4$ & $2^{582}\,3^{297}\,5^{91}\,7^{145}$ & $2^{169}\,3^{70}\,5^{32}\,7^{3}\,11$\\
$5$ & $2^{1468}\,3^{517}\,5^{274}\,7^{72}\,13^{2}$ & $2^{167}\,3^{94}\,5^{43}\,7\cdot11$\\
$6$ & $2^{2394}\,3^{912}\,5^{735}\,7^{287}\,13^{2}$ & $2^{273}\,3^{144}\,5^{67}\,7^{2}\,17$\\
\bottomrule
\end{tabular}
\end{center}
For every prime in this table and the corresponding system there is a configuration over a finite field of characteristic $p$, namely the field with $32$, $27$, $25$, $49$, $121$, $169$ or $17$ elements for $p=2,3,5,7,11,13,17$, at which the system has only the zero solution, by exact elimination over that field.
The one exception is the core system for $c=4$ in characteristic two, where the configuration is on a graph core: there are explicit $q_1,\dots,q_4$ over the field with $32$ elements, sets $\mathcal L$ and $\mathcal B$, points $\mathcal T_0$ and $t_1,t_2$, for which the hypotheses of \cref{app:PC1:lem21} hold and the core system has rank $258$; and for the same $q_i$ there are standard nodes, points and scalars at which the limiting axis system has rank $102$.
\end{proof}

\begin{remark}\label{app:PC1:rem2}
The data of \cref{app:PC1:lem22} are in the following files of the supplementary archive.
For $c=3,4$ they are in the directory \texttt{29\_round21\_four\_quadric\_sources}:
\begin{itemize}
\item \texttt{round21\_cert\_3\_0\_core.json} and \texttt{round21\_cert\_3\_0\_axislimit.json};
\item \texttt{round21\_cert\_4\_0\_core.json} and \texttt{round21\_cert\_4\_0\_axislimit.json};
\item \texttt{round21\_cert\_4\_0\_graph\_axislimit.json}.
\end{itemize}
The graph core in characteristic two is contained in the last entry of the third file, which lists the coefficients of $q_1,\dots,q_4$, the sets $\mathcal L$ and $\mathcal B$ and the points; its limiting axis configuration is in the fifth file.
For $c=5,6$ they are in the directory \texttt{29\_round22\_six\_quadric\_sources}:
\begin{itemize}
\item \texttt{round22\_cert\_5\_0\_augcore.json} and \texttt{round22\_cert\_5\_0\_axislimit.json};
\item \texttt{round22\_cert\_6\_0\_augcore.json} and \texttt{round22\_cert\_6\_0\_axislimit\_grid.json}.
\end{itemize}
Each file contains the two rational configurations with the selected columns, the determinant, the integer of excluded factors and $\beta$, the greatest common divisor with its factorization, and the configurations over finite fields, encoded as in \cref{app:PC1:rem1}.
For the larger augmented core systems the core points of the rational configurations are taken on a grid with integer coordinates in which a few points are replaced by other points; this keeps the integers small.
According to the documentation in the archive, the verification program supplied there recomputes all matrices, determinants, contents and factorizations exactly, and the finite field ranks by exact elimination.
The documentation also states that the determinants were recomputed by a second, independent exact integer routine for $c=3$ and $c=4$, for both systems with $c=5$ and for the limiting axis system with $c=6$.
The computations establish \cref{app:PC1:lem22} and nothing more; the passage to all $e\ge2c$ is \cref{app:PC1:lem20}.
The file \texttt{round22\_field\_witnesses.json} in the same directory contains a second set of finite field configurations for $c=5,6$ in the characteristics $2,3,5,7,11,13,17,101$, which is not needed for the proof.
\end{remark}

\begin{proposition}\label{app:PC1:prop6}
Let $k$ be an algebraically closed field, $3\le c\le6$ and $e\ge2c$.
There is a witness for $(e,c,2)$ over $k$.
\end{proposition}

\begin{proof}
Apply \cref{app:PC1:lem20} to the core of \cref{app:PC1:lem22} with $r=e-2c$.
\end{proof}

\subsubsection{Top corrections and the proof of the theorem}\label{sec:app:PC1:shift}

\Cref{app:PC1:prop2} gives the bound for the universal graded laws, whose quadratic relations hold exactly.
In the universal law of a chart the relations hold only up to the top corrections, $Q_a(x)=\sum_s\tau_{a,s}l_s$.
When $c=0$ there are no corrections.
For $g=2$ and $c\ge1$ we remove them by changing the generators $x_i$ by elements of $W$.
Such a change does not affect the quadratic product or the cubic map, and it changes the corrections by a linear function of the shifts.
Where this linear function is onto, the corrections can be cancelled.
It is onto only on an open subset, and we avoid inverting anything on the given law by adjoining auxiliary variables, as in the proof of \cref{src:4.4}.

\begin{lemma}\label{app:PC1:lem23}
Let a structural law over a ring $R$ lie in the chart $(\mathcal P,\mathcal C)$ with respect to a basis $x_1,\dots,x_e$ of $V$, and let $l_1,\dots,l_g$ be a basis of $L$.
Let $Q_1,\dots,Q_c$ be the basis of $\ker\beta$ normalized at $\mathcal P$, and let $\lambda$ be the classifying homomorphism.
For $u=(u_1,\dots,u_e)\in W^e$ put
\[
\delta_a(u)=Q_a(x+u)-Q_a(x)\in L\qquad(1\le a\le c).
\]
\begin{enumerate}[label=(\roman*)]
\item The map $\delta=(\delta_1,\dots,\delta_c)\colon W^e\to L^c$ is $R$-linear.
If $Q_a=\sum_{i\le j}Q_{a,ij}x_ix_j$, then $\delta_a(u)=\sum_{i\le j}Q_{a,ij}(x_iu_j+x_ju_i)$.
\item The elements $x'_i=x_i+u_i$ span a free submodule $V'$, and $R1\oplus V'\oplus W\oplus L$ is a structural law on the same algebra.
It lies in the chart $(\mathcal P,\mathcal C)$ with respect to the basis $x'$, and its classifying homomorphism $\lambda'$ satisfies $\lambda'(q_{a,m})=\lambda(q_{a,m})$, $\lambda'(\varphi_{s,m})=\lambda(\varphi_{s,m})$ and
\[
\sum_s\lambda'(\tau_{a,s})\,l_s=\sum_s\lambda(\tau_{a,s})\,l_s+\delta_a(u).
\]
\item If $\gamma$ is an invertible $c\times c$ matrix and $Q'=\gamma Q$, then the map defined with $Q'$ in place of $Q$ is $\gamma\delta$.
In particular whether $\delta$ is onto does not depend on the chart in which it is computed.
\end{enumerate}
\end{lemma}

\begin{proof}
For $u,u'\in W$ and $x,y\in V$ we have $(x+u)(y+u')=xy+xu'+uy$, since $W^2=0$, and $xu',uy\in L$.
This gives (i).
In particular $F(x+u)-F(x)\in L$ for every quadratic form $F$, so the component of $F(x')$ in $W$ is that of $F(x)$.
For three elements, $(x+u)(y+u')(z+u'')=xyz$, because $(xy)u''\in(W\oplus L)W=0$ and the terms of $L$ are annihilated by $V\oplus W$.
The submodule $V'$ is free with basis $x'$, and $R1\oplus V'\oplus W\oplus L$ is the whole algebra because $x'_i\equiv x_i$ modulo $W$.
The inclusions of \cref{src:15.1:def1} hold for $V'$ because they hold for $V$ and $u_i\in W$.
The quadratic product $\beta'$ of the new law, computed in the basis $x'$, equals $\beta$, because the components in $W$ agree.
So the new law lies in the same chart, with the same normalized basis $Q$ of the kernel.
Since the products of three elements of $V'$ are the products of the corresponding elements of $V$, the rules (i) and (ii) of \cref{app:PC1:lem2} give the same values, and rule (iii) gives $Q_a(x')=Q_a(x)+\delta_a(u)$.
For (iii) of the present lemma, $Q'_b(x+u)-Q'_b(x)=\sum_a\gamma_{ba}\delta_a(u)$.
\end{proof}

We call $\delta$ the shift map of the law.
For the universal law of a chart, write $u_j=\sum_{m\in\mathcal N_2}c_{j,m}w_m$.
Then $x_iu_j=\sum_mc_{j,m}\sum_s\Phi_s(x_im)\,l_s$, so the matrix of $\delta$ with respect to the coordinates $c_{j,m}$ and the basis $(l_s)$ of each copy of $L$ has $cg$ rows and $eh$ columns, and its entries are polynomials in the $q_{a,m}$ and $\varphi_{s,m}$; they lie in $U_{\mathcal P,\mathcal C}$ and do not involve $\tau$.
We call it the universal shift matrix of the chart.

\begin{lemma}\label{app:PC1:lem24}
Let $g=2$, $c\ge1$ and $e\ge2c$, let $(\mathcal P,\mathcal C)$ be a pivot choice, and let $k$ be a field with $U_{\mathcal P,\mathcal C}\otimes k\ne0$.
Then some minor of size $2c$ of the universal shift matrix of the chart is not zero in $U_{\mathcal P,\mathcal C}\otimes k$.
\end{lemma}

\begin{proof}
We may assume $k$ algebraically closed, since $U_{\mathcal P,\mathcal C}\otimes k$ embeds into its extension to an algebraic closure.
Consider the pivot choice $(\mathcal P',\mathcal C')$ with $\mathcal P'=\{x_1x_2,x_3x_4,\dots,x_{2c-1}x_{2c}\}$, which exists since $e\ge2c$, and with $\mathcal C'$ the set of the monomials $x_jx_{2a-1}x_{2a}$.
These are $ce$ distinct monomials, because a cubic monomial cannot contain two of the disjoint pairs, so the consequence minor of $Q=(x_1x_2,\dots,x_{2c-1}x_{2c})$ at $\mathcal C'$ is one.
Let $\Phi$ be the cubic map with values in $k^2$ given by $\Phi_1(x_{2a-1}^3)=1$ and $\Phi_2(x_{2a}^3)=1$ for $1\le a\le c$, and zero at all other cubic monomials.
It vanishes on the forms $x_jQ_a$, which are monomials containing two distinct variables.
So there is a homomorphism $U_{\mathcal P',\mathcal C'}\to k$ with $q\mapsto0$ and $\varphi_{s,m}\mapsto\Phi_s(m)$ for $m\in\mathcal N'_3$, and the base change of the universal graded law along it has normalized relations $Q$ and cubic map $\Phi$.
In this law shift $x_{2a}$ by $w_{x_{2a-1}^2}$, which is a basis vector of $W$ because $x_{2a-1}^2\notin\mathcal P'$.
By \cref{app:PC1:lem23}(i), $\delta_b$ of this shift is $\delta_{ab}\,x_{2a-1}w_{x_{2a-1}^2}=\delta_{ab}\Phi(x_{2a-1}^3)=\delta_{ab}\,l_1$.
In the same way the shift of $x_{2a-1}$ by $w_{x_{2a}^2}$ gives $\delta_{ab}\,l_2$.
So the $2c$ columns of the shift matrix for these shifts form the identity matrix up to order, and the corresponding minor $\mu'$ of the universal shift matrix of $(\mathcal P',\mathcal C')$ is not zero in $U_{\mathcal P',\mathcal C'}\otimes k$.

Let $\delta^\cap\in U_{\mathcal P',\mathcal C'}$ be the element $\pi_{\mathcal P}(Q')\Delta_{\mathcal C}(Q')$ of \cref{app:PC1:lem4}, formed for the universal forms $Q'$ of $(\mathcal P',\mathcal C')$.
Both charts are not empty over $k$, so $\delta^\cap\ne0$ in the domain $U_{\mathcal P',\mathcal C'}\otimes k$ by \cref{app:PC1:lem4}(ii).
Hence $\delta^\cap\mu'\ne0$, and since $k$ is infinite there is a homomorphism $U_{\mathcal P',\mathcal C'}\otimes k\to k$ at which $\delta^\cap$ and $\mu'$ do not vanish.
The corresponding law over $k$ lies in the chart $(\mathcal P,\mathcal C)$, and its shift map is onto.
Its classifying homomorphism for the chart $(\mathcal P,\mathcal C)$ is a homomorphism $U_{\mathcal P,\mathcal C}\to k$, and at it the universal shift matrix of $(\mathcal P,\mathcal C)$ is the matrix of the shift map of this law, with respect to the basis of $W$ formed by the elements $m(x)$, $m\in\mathcal N_2$; the shift map depends on these elements only modulo $L$, which $V$ annihilates.
By \cref{app:PC1:lem23}(iii) this matrix has rank $2c$, so one of its minors of size $2c$ does not vanish, and the same minor of the universal shift matrix is not zero in $U_{\mathcal P,\mathcal C}\otimes k$.
\end{proof}

\begin{proposition}\label{app:PC1:prop7}
Let $g=2$, $c\ge1$ and $e\ge2c$.
Suppose that for every pivot choice $(\mathcal P,\mathcal C)$ the universal graded law of the chart has multiplication rate at most $n$ over $U_{\mathcal P,\mathcal C}$, and that all its base changes to algebraically closed fields are smoothable.
Then the same holds for the universal law of every chart over $U^{\mathrm{top}}_{\mathcal P,\mathcal C}$.
\end{proposition}

\begin{proof}
Fix $(\mathcal P,\mathcal C)$ and write $U=U_{\mathcal P,\mathcal C}$ and $U^{\mathrm{top}}=U[\tau]$.
If $U=0$ there is nothing to prove.
Let $\mu_1,\dots,\mu_N$ be the minors of size $2c$ of the universal shift matrix $S$, and let $S_\nu$ be the square submatrix whose determinant is $\mu_\nu$.
Adjoin independent variables $\lambda_1,\dots,\lambda_N$ and put
\[
d=\sum_\nu\lambda_\nu\mu_\nu\in U^{\mathrm{top}}[\lambda],\qquad U''=U^{\mathrm{top}}[\lambda][d^{-1}].
\]
Let $p$ be a prime with $U/pU\ne0$.
By \cref{app:PC1:lem24}, applied with $k=\F_p$, some $\mu_\nu$ is not zero in the domain $U/pU$, so $d$ is not zero modulo $p$.
By \cref{app:PC1:lem5} the homomorphism $U^{\mathrm{top}}[\lambda]\to U''$ is additively pure.
So is $U^{\mathrm{top}}\to U^{\mathrm{top}}[\lambda]$, because for every abelian group $G$ the group $G\otimes U^{\mathrm{top}}$ is a direct summand of $G\otimes U^{\mathrm{top}}[\lambda]$.
Hence $U^{\mathrm{top}}\to U''$ is additively pure.

Over $U''$ let $E_\nu$ be the matrix with $eh$ rows and $2c$ columns that places the rows of the adjugate of $S_\nu$ at the positions of the columns of $S_\nu$ and has zeros elsewhere, so that $SE_\nu=S_\nu$, and put
\[
\rho=d^{-1}\sum_\nu\lambda_\nu\,E_\nu\operatorname{adj}(S_\nu).
\]
Then $S\rho=d^{-1}\sum_\nu\lambda_\nu\,S_\nu\operatorname{adj}(S_\nu)=d^{-1}\sum_\nu\lambda_\nu\mu_\nu I=I$.
Let $u\in W^e$ be the vector with coordinates $\rho(-\tau)$, where $\tau$ is the column of the $2c$ corrections $\tau_{a,s}$.
By \cref{app:PC1:lem23}(ii), the universal law over $U''$ with the basis $x'=x+u$ of $V'$ lies in the chart, has the classifying homomorphism $q\mapsto q$, $\varphi\mapsto\varphi$, $\tau\mapsto\tau+S\rho(-\tau)=0$.
So it is isomorphic to the base change of the universal graded law along the inclusion $U\to U''$.
Isomorphic algebras have multiplication tensors that differ by invertible maps on the legs, and base change does not increase asymptotic rank, so the rate of the universal law over $U''$ is at most $n$.
\Cref{src:2.5} gives the bound over $U^{\mathrm{top}}$.

For smoothability let $k$ be algebraically closed with $U\otimes k\ne0$.
The scheme $\Spec(U^{\mathrm{top}}\otimes k)$ is an open subset of an affine space, hence irreducible.
The homomorphisms $U^{\mathrm{top}}\otimes k\to k$ at which some $\mu_\nu$ does not vanish form a nonempty open subset, by \cref{app:PC1:lem24}.
At such a point the shift map of the law over $k$ is onto, a shift as above removes the corrections, and the law is isomorphic to a base change of the universal graded law, hence smoothable.
The laws over $k$ at which the universal law is smoothable form a closed subset, the inverse image of the closure of the split laws under the morphism given by the structure constants in the basis $1,x_i,w_m,l_s$.
It contains a dense subset, so it is everything.
\end{proof}

\begin{proof}[Proof of \cref{app:PC1:charts}]
By \cref{app:PC1:prop1} it suffices to show, for every pivot choice $(\mathcal P,\mathcal C)$, that the universal law of the chart has multiplication rate at most $n$ over $U^{\mathrm{top}}_{\mathcal P,\mathcal C}$ and that its base changes to algebraically closed fields are smoothable.

Witnesses exist over every algebraically closed field in the following cases: for $c=0$ and $g\le3$ by \cref{app:PC1:prop3}; for $c=1$, $g=2$, $e\ge2$ by \cref{app:PC1:prop4}; for $c=2$, $g=2$, $e\ge4$ by \cref{app:PC1:prop5}; and for $3\le c\le6$, $g=2$, $e\ge2c$ by \cref{app:PC1:prop6}.
These are exactly the ranges (a) and (b).
A permutation of the coordinates carries a witness to a witness, so the dependent coordinates can be taken to be the same set in every characteristic.
By \cref{app:PC1:prop2}, the universal graded law of every chart has rate at most $n$, and its base changes to algebraically closed fields are smoothable.
When $c=0$ the universal law has no corrections and equals the universal graded law.
When $c\ge1$ we are in range (a), so $g=2$ and $e\ge2c$, and \cref{app:PC1:prop7} gives the assertions for the universal law.
\end{proof}

\subsubsection{Three top directions with quadratic relations}\label{sec:app:PC1:kernel}

For the four pairs $(e,c)$ of \cref{app:PC1:extra} we use a variant of the construction without weights.
The top layer of the law at $t=0$ is now spanned by the values of $g$ chosen cubic monomials at the $n$ points.
The other cubic monomials are expressed through them by the linear relations that hold among the vectors of values, and these relations give the cubic map.
Since there are no weights, there are no extra points, and the top corrections are produced by moving the points with $t$ off the quadrics, in the way that the corrections prescribe.
This removes the need for the shift map of \cref{sec:app:PC1:shift}.
The price is that the construction gives cubic maps that are normalized on the chosen monomials, and a separate step passes to arbitrary cubic maps.
For the four pairs the points lie on the quadrics $x_a^2=x_a$, $a\le c$, so that their first $c$ coordinates are zero or one.

Fix $e,c,g$ with $\nu=C_e-ce\ge g$, a pivot choice $(\mathcal P,\mathcal C)$ and a set $\mathcal B_3\subseteq\mathcal N_3$ of $g$ monomials.
Let $\mathcal O=\mathcal N_3\setminus\mathcal B_3$, a set of $\nu-g$ monomials, and $\mathcal B=\mathcal M_2\cup\mathcal B_3$, a set of $n$ monomials.
We index the basis of $L$ by $\mathcal B_3$.
Let $\theta_{k,j}$, for $k\in\mathcal B_3$ and $j\in\mathcal O$, and $\tau_{a,k}$, for $a\le c$ and $k\in\mathcal B_3$, be independent variables, and put
\[
U^{\mathrm{nor}}=\Z[q,\theta][\Delta^{-1}],\qquad U^{\mathrm{nor,top}}=U^{\mathrm{nor}}[\tau] .
\]
The normalized universal law is the base change of the universal law of the chart $(\mathcal P,\mathcal C)$ along the homomorphism $U^{\mathrm{top}}_{\mathcal P,\mathcal C}\to U^{\mathrm{nor,top}}$ that maps $q\mapsto q$, $\tau\mapsto\tau$, $\varphi_{k',m}\mapsto\delta_{k'm}$ for $m\in\mathcal B_3$ and $\varphi_{k,j}\mapsto\theta_{k,j}$ for $j\in\mathcal O$.
Its cubic map sends $m\in\mathcal B_3$ to $l_m$ and $j\in\mathcal O$ to $\sum_k\theta_{k,j}l_k$.

\begin{lemma}\label{app:PC1:lem25}
Let $(\mathcal P_0,\mathcal C_0)$ be a pivot choice with $U_{\mathcal P_0,\mathcal C_0}\otimes\F_p\ne0$ for every prime $p$, and let $\mathcal B_3$ be as above.
Suppose that the normalized universal law has multiplication rate at most $n$ over $U^{\mathrm{nor,top}}$ and that its base changes to algebraically closed fields are smoothable.
Then for every pivot choice $(\mathcal P,\mathcal C)$ the universal law of the chart has multiplication rate at most $n$ over $U^{\mathrm{top}}_{\mathcal P,\mathcal C}$, and its base changes to algebraically closed fields are smoothable.
\end{lemma}

\begin{proof}
First let $(\mathcal P,\mathcal C)=(\mathcal P_0,\mathcal C_0)$ and write $U^{\mathrm{top}}$ for $U^{\mathrm{top}}_{\mathcal P_0,\mathcal C_0}$.
Let $d$ be the determinant of the $g\times g$ matrix $\varphi_{\mathcal B_3}=(\varphi_{s,m})_{s\le g,\,m\in\mathcal B_3}$.
It is the determinant of a matrix of distinct variables, so it is not zero modulo any prime, and $U^{\mathrm{top}}\to U^{\mathrm{top}}[d^{-1}]$ is additively pure by \cref{app:PC1:lem5}.
Over $U^{\mathrm{top}}[d^{-1}]$ put $l'_m=\sum_s\varphi_{s,m}l_s$ for $m\in\mathcal B_3$, a new basis of $L$.
In this basis the cubic map sends $m\in\mathcal B_3$ to $l'_m$, and it sends $j\in\mathcal O$ and the corrections $Q_a(x)$ to the vectors with coordinates $\varphi_{\mathcal B_3}^{-1}(\varphi_{s,j})_s$ and $\varphi_{\mathcal B_3}^{-1}(\tau_{a,s})_s$.
By \cref{app:PC1:lem2}, the universal law with the bases $x$ and $l'$ is isomorphic to the base change of the normalized universal law along the homomorphism $U^{\mathrm{nor,top}}\to U^{\mathrm{top}}[d^{-1}]$ given by $q\mapsto q$ and these coordinates.
So its rate over $U^{\mathrm{top}}[d^{-1}]$ is at most $n$, and \cref{src:2.5} gives the bound over $U^{\mathrm{top}}$.
Over an algebraically closed field $k$ with $U_{\mathcal P_0,\mathcal C_0}\otimes k\ne0$ the same isomorphism shows that the base change of the universal law is smoothable at every point of the irreducible variety $\Spec(U^{\mathrm{top}}\otimes k)$ where $d$ does not vanish.
These points are dense, and the smoothable points form a closed subset, as in the proof of \cref{app:PC1:prop7}.

Now let $(\mathcal P,\mathcal C)$ be arbitrary, and let $\delta$, $\delta'$ and $\iota$ be as in \cref{app:PC1:lem4}, with $(\mathcal P',\mathcal C')=(\mathcal P_0,\mathcal C_0)$.
Over $U^{\mathrm{top}}_{\mathcal P,\mathcal C}[\delta^{-1}]$ the universal law of $(\mathcal P,\mathcal C)$ lies in the chart $(\mathcal P_0,\mathcal C_0)$, so it is isomorphic to the base change of the universal law of that chart along $\iota$, and its rate is at most $n$ by the first part.
If $p$ is a prime with $U_{\mathcal P,\mathcal C}\otimes\F_p\ne0$, both charts are not empty over $\F_p$, and $\delta$ is not zero modulo $p$ by \cref{app:PC1:lem4}(ii).
So $U^{\mathrm{top}}_{\mathcal P,\mathcal C}\to U^{\mathrm{top}}_{\mathcal P,\mathcal C}[\delta^{-1}]$ is additively pure by \cref{app:PC1:lem5}, and \cref{src:2.5} gives the bound.
Smoothability follows in the same way from the density of the points where $\delta\ne0$, which is \cref{app:PC1:lem4}(ii).
\end{proof}

The degeneration now takes place over a ring of formal power series, and we need the analogue of \cref{src:14.9:lem1} for it.

\begin{lemma}\label{app:PC1:lem26}
Let $B$ be a nonzero commutative ring and $T(t)$ a tensor of fixed format over $B[[t]]$.
If the asymptotic rank of $T(t)$ over $B((t))=B[[t]][t^{-1}]$ is at most $r$, then $\tR_B(T(0))\le r$.
\end{lemma}

\begin{proof}
We follow the proof of \cref{src:14.9:lem1}.
Let $m$ be the order of the tensor, fix $\epsilon>0$, and choose $k$ and a decomposition of $T(t)^{\otimes k}$ over $B((t))$ into $b\le(r+\epsilon)^k$ pure tensors.
Only finitely many negative powers of $t$ occur in it, so
\[
t^aT(t)^{\otimes k}=\sum_{i=1}^bU_{i1}(t)\otimes\cdots\otimes U_{im}(t)
\]
with $a\ge0$ and vectors $U_{ij}(t)$ over $B[[t]]$; the identity holds over $B[[t]]$ because $t$ is not a zero divisor there.
Take the $N$th tensor power and compare the coefficients of $t^{aN}$.
On the left we get $T(0)^{\otimes kN}$.
On the right each of the $b^N$ words gives a pure tensor whose legs are vectors of power series.
Its coefficient of $t^{aN}$ is the sum, over the exponents $j_1,\dots,j_m\ge0$ with $j_1+\dots+j_m=aN$, of the pure tensors formed by the coefficients of $t^{j_1},\dots,t^{j_m}$ in the legs.
There are at most $(aN+1)^{m-1}$ such exponent vectors.
Hence $R_B(T(0)^{\otimes kN})\le b^N(aN+1)^{m-1}$, and taking $kN$th roots as $N$ grows gives $\tR_B(T(0))\le b^{1/k}\le r+\epsilon$.
\end{proof}

\begin{definition}\label{app:PC1:def9}
Let $B'$ be a nonzero ring.
A configuration without weights over $B'$ for $(\mathcal P,\mathcal C,\mathcal B_3)$ consists of forms $Q_a$ normalized at $\mathcal P$ with $\Delta_{\mathcal C}(Q)$ a unit, polynomials $D_a$ of degree at most one, and points $\xi_1,\dots,\xi_n\in B'^e$ on the quadrics $Q_a+D_a=0$, such that the $n\times n$ matrix $E=(m(\xi_v))$, with $m\in\mathcal B$, is invertible.
We put $\Theta=E^{-1}E_{\mathcal O}$, where $E_{\mathcal O}=(m(\xi_v))$ with $m\in\mathcal O$.
\end{definition}

So $\operatorname{ev}(j)=\sum_{m\in\mathcal B}\Theta_{m,j}\operatorname{ev}(m)$ for $j\in\mathcal O$, that is, the polynomial
\[
F_j=j-\sum_{m\in\mathcal B}\Theta_{m,j}\,m
\]
vanishes at all points.
Its part of degree three, $j-\sum_{k\in\mathcal B_3}\Theta_{k,j}k$, is the normalized cubic relation of the law that the configuration produces.

\begin{lemma}\label{app:PC1:lem27}
Let $(Q,D,\xi)$ be a configuration without weights over $B'$, let $\mathcal Z$ be a set of $c$ dependent coordinates such that the determinants $j_v$ of the partial derivatives of the $Q_a+D_a$ with respect to them at $\xi_v$ are units, and let $\tau_{a,k}\in B'$.
Put $T_a=\sum_{k\in\mathcal B_3}\tau_{a,k}\,k$.
\begin{enumerate}[label=(\roman*)]
\item There are unique points $\xi_v(t)\in B'[[t]]^e$ with $\xi_v(0)=\xi_v$, with the free coordinates of $\xi_v$, and with $(Q_a+D_a-tT_a)(\xi_v(t))=0$ for all $a$.
\item Let $\operatorname{ev}_t(f)=(f(\xi_v(t)))_v\in B'[[t]]^n$.
The $B'[[t]]$-submodule $\mathfrak A$ of $B'[[t]]^n$ spanned by the vectors $t^{\deg m}\operatorname{ev}_t(m)$, $m\in\mathcal B$, is free on these vectors, it is a subalgebra, and $\mathfrak A[t^{-1}]=B'((t))^n$.
\item Let $x_i$, $w_m$ and $l_k$ be the classes in $\mathfrak A/t\mathfrak A$ of $t\operatorname{ev}_t(x_i)$, of $t^2\operatorname{ev}_t(m)$ for $m\in\mathcal N_2$ and of $t^3\operatorname{ev}_t(k)$ for $k\in\mathcal B_3$.
Then $\mathfrak A/t\mathfrak A$ is a structural law of type $(1,e,h,g)$ that lies in the chart $(\mathcal P,\mathcal C)$ and is the base change of the normalized universal law along the homomorphism $q\mapsto q$, $\theta_{k,j}\mapsto\Theta_{k,j}$, $\tau_{a,k}\mapsto\tau_{a,k}$, with the bases corresponding.
\item The multiplication rate of $\mathfrak A/t\mathfrak A$ over $B'$ is at most $n$.
\end{enumerate}
\end{lemma}

\begin{proof}
(i) Apply \cref{app:PC1:lem8} with the single variable $t$ to the polynomials $Q_a+D_a-tT_a$ in the dependent coordinates, the free coordinates being fixed at those of $\xi_v$.

(ii) The matrix of the vectors $\operatorname{ev}_t(m)$, $m\in\mathcal B$, has constant term $E$, so its determinant is a unit of $B'[[t]]$.
Hence these vectors form a basis of $B'[[t]]^n$, and the vectors $X_m=t^{\deg m}\operatorname{ev}_t(m)$ are linearly independent and form a basis of $B'((t))^n$ after $t$ is inverted.
The vector $X_1$ is the unit.
For two monomials $m,m'\in\mathcal B$ the product $X_mX_{m'}$ is $t^d\operatorname{ev}_t(mm')$ with $d=\deg m+\deg m'$.
Write $\operatorname{ev}_t(mm')=\sum_{s\in\mathcal B}c_s(t)\operatorname{ev}_t(s)$ with $c_s(t)\in B'[[t]]$.
If $d\ge3$, then $X_mX_{m'}=\sum_sc_s(t)\,t^{d-\deg s}X_s$ lies in $\mathfrak A$, and it lies in $t\mathfrak A$ if $d\ge4$.
If $d\le2$, then $mm'$ is a monomial of degree at most two.
If it lies in $\mathcal M_2$, the product is a basis vector.
Otherwise it is a pivot $p_a$, and since $p_a=Q_a-\sum_{m''\in\mathcal N_2}q_{a,m''}m''$, the equations of (i) give, with $D_a=d_{a,0}+\sum_id_{a,i}x_i$,
\[
t^2\operatorname{ev}_t(p_a)=-\sum_{m''\in\mathcal N_2}q_{a,m''}X_{m''}-t\sum_id_{a,i}X_{x_i}-t^2d_{a,0}X_1+\sum_{k\in\mathcal B_3}\tau_{a,k}X_k ,
\]
which lies in $\mathfrak A$.

(iii) By (ii), $\mathfrak A/t\mathfrak A$ is free over $B'$ on $1$, the $x_i$, the $w_m$ and the $l_k$.
The products are: $x_ix_j=w_{x_ix_j}$ if $x_ix_j\in\mathcal N_2$, and $x_ix_j=-\sum_{m''}q_{a,m''}w_{m''}+\sum_k\tau_{a,k}l_k$ if $x_ix_j=p_a$; for a cubic monomial $m'$ the product of the corresponding three generators is the class of $t^3\operatorname{ev}_t(m')$, which is $\sum_{k\in\mathcal B_3}c_k(0)\,l_k$, where $c_k(0)$ are the coefficients of $\operatorname{ev}(m')$ in the basis $\operatorname{ev}(\mathcal B)$ at $t=0$; all products of degree at least four vanish.
So the algebra is a structural law with onto quadratic product and kernel spanned by the $Q_a$, and it lies in the chart.
Its cubic map sends $k\in\mathcal B_3$ to $l_k$ and $j\in\mathcal O$ to $\sum_k\Theta_{k,j}l_k$, and $Q_a(x)=\sum_k\tau_{a,k}l_k$.
By \cref{app:PC1:lem2} it is the base change of the normalized universal law along the stated homomorphism, and the isomorphism maps the universal $w_m$ to $m(x)=w_m$.

(iv) The multiplication tensor of $\mathfrak A$ is a tensor over $B'[[t]]$ which over $B'((t))$ is the multiplication tensor of a split algebra of rank $n$ in another basis, of rank at most $n$.
Apply \cref{app:PC1:lem26}.
\end{proof}

The ring of configurations is the ring $P$ of \cref{sec:app:PC1:points} without the matrix $\Omega$.
Let $P^{\mathrm u}$ be defined like $P$ but without the variables $\Omega$ and without inverting $\det\Omega$; the proof of \cref{app:PC1:lem10} shows that it is flat over $\Z$.
Let $P^{\mathrm u}_{\mathcal P,\mathcal C,\mathcal B_3}$ be its localization at $\pi_{\mathcal P}(F^{(2)})\,\Delta_{\mathcal C}(F^{(2)})\det E$, where $E$ is the matrix of values of $\mathcal B$ at the $n$ points.
Over it, as in \cref{sec:app:PC1:points}, $(\Gamma^{-1}F^{(2)},\Gamma^{-1}(F-F^{(2)}),\xi)$ is a configuration without weights, the universal one, and its matrix $\Theta$ defines a homomorphism
\[
\psi^{\mathrm u}\colon U^{\mathrm{nor}}\longrightarrow P^{\mathrm u}_{\mathcal P,\mathcal C,\mathcal B_3},\qquad q\mapsto q,\quad\theta_{k,j}\mapsto\Theta_{k,j} .
\]

\begin{definition}\label{app:PC1:def10}
Let $k$ be an algebraically closed field.
A witness without weights for $(e,c,g)$ over $k$ consists of polynomials $F^0_1,\dots,F^0_c$ of degree two, dependent coordinates $\mathcal Z$, a pivot choice $(\mathcal P,\mathcal C)$, a set $\mathcal B_3\subseteq\mathcal N_3$ of $g$ monomials and points $\xi^0_1,\dots,\xi^0_n\in k^e$ that satisfy (W1) and (W2) of \cref{app:PC1:def5} and the following two conditions.
\begin{enumerate}[label=(U\arabic*)]
\setcounter{enumi}{2}
\item The matrix $E^0=(m(\xi^0_v))$, $m\in\mathcal B$, is invertible.
\item Let $\Theta^0=(E^0)^{-1}E^0_{\mathcal O}$ and $F_j=j-\sum_{m\in\mathcal B}\Theta^0_{m,j}m$ for $j\in\mathcal O$.
The linear map that sends tangent vectors $\eta_v$ at the points $\xi^0_v$ and scalars $\sigma_{a,u}$, for $a\le c$ and $u\in\{1,x_1,\dots,x_e\}$, to the family indexed by $(k,j)\in\mathcal B_3\times\mathcal O$ of the numbers
\[
\sum_{v=1}^n\bigl((E^0)^{-1}\bigr)_{k,v}\,\nabla F_j(\xi^0_v)\cdot\Bigl(\eta_v+\sum_{a,u}\sigma_{a,u}\,\partial_{a,u}\xi^0_v\Bigr)
\]
is onto.
\end{enumerate}
\end{definition}

The vector $\partial_{a,u}\xi$ is defined by \eqref{eq:PC1:displacement}.
Condition (U4) says that the coefficients of the normalized cubic relations can be varied freely, to first order, by moving the points along the quadrics and by changing the constant and linear coefficients of the quadrics while their leading forms stay fixed.

\begin{proposition}\label{app:PC1:prop8}
Fix $e,c,g$, a set $\mathcal Z$ of dependent coordinates, a pivot choice $(\mathcal P,\mathcal C)$ and $\mathcal B_3$.
Suppose that for every prime field there is a witness without weights with these data over an algebraic closure of that field.
Then the following hold.
\begin{enumerate}[label=(\roman*)]
\item For every field $k$ the homomorphism $\psi^{\mathrm u}\otimes k$ is injective.
\item The homomorphisms $\psi^{\mathrm u}$ and $\psi^{\mathrm u}[\tau]\colon U^{\mathrm{nor,top}}\to P^{\mathrm u}_{\mathcal P,\mathcal C,\mathcal B_3}[\tau]$ are additively pure.
\item The normalized universal law has multiplication rate at most $n$ over $U^{\mathrm{nor,top}}$.
\item Its base changes to algebraically closed fields are smoothable.
\end{enumerate}
\end{proposition}

\begin{proof}
(i) As in Step 2 of the proof of \cref{app:PC1:prop2} it suffices to treat an algebraic closure $k$ of a prime field, over which a witness $(F^0,\xi^0)$ is given.
Define $\rho\colon P^{\mathrm u}_{\mathcal P,\mathcal C,\mathcal B_3}\otimes k\to k[[\sigma]]$ as in Step 3 of that proof, without the variables for $\Omega$.
The inverted elements are mapped to units by (W1), (W2) and (U3).
The images $\hat q_{a,m}$ have linear parts that are linearly independent on the variables $\sigma_{a,m}$ with $m\in\mathcal N_2$, as there.
Let $\Sigma'$ be the set of the remaining variables other than the $\sigma_{a,m}$ with $\deg m=2$, and set the variables outside $\Sigma'$ to zero.
Differentiating $\hat E\hat\Theta=\hat E_{\mathcal O}$ gives $E^0\hat\Theta^{(1)}=\hat E^{(1)}_{\mathcal O}-\hat E^{(1)}\Theta^0$.
The row $v$ of the right side has the entries $\nabla j(\xi^0_v)\cdot\hat\xi^{(1)}_v-\sum_{m\in\mathcal B}\Theta^0_{m,j}\nabla m(\xi^0_v)\cdot\hat\xi^{(1)}_v=\nabla F_j(\xi^0_v)\cdot\hat\xi^{(1)}_v$.
Hence
\[
\hat\Theta^{(1)}_{k,j}=\sum_v\bigl((E^0)^{-1}\bigr)_{k,v}\,\nabla F_j(\xi^0_v)\cdot\hat\xi^{(1)}_v ,
\]
and by \eqref{eq:PC1:linearpoint} and (U4) the linear forms $\hat\Theta^{(1)}_{k,j}$, $k\in\mathcal B_3$, $j\in\mathcal O$, are linearly independent on $\Sigma'$.
As in Step 4 of the proof of \cref{app:PC1:prop2}, the linear parts of all $\hat q_{a,m}$ and $\hat\Theta_{k,j}$ are linearly independent, so these power series are algebraically independent by \cref{app:PC1:lem9}.
Since $\Delta$ is mapped to a unit, $\rho\circ(\psi^{\mathrm u}\otimes k)$ is injective on $U^{\mathrm{nor}}\otimes k$.

(ii) The ring $P^{\mathrm u}_{\mathcal P,\mathcal C,\mathcal B_3}$ is torsion-free, so (i) and \cref{src:14.8:lem1} give the additive purity of $\psi^{\mathrm u}$, as in Step 1 of the proof of \cref{app:PC1:prop2}.
For an abelian group $G$, the map $G\otimes U^{\mathrm{nor}}[\tau]\to G\otimes P^{\mathrm u}_{\mathcal P,\mathcal C,\mathcal B_3}[\tau]$ is the direct sum, over the monomials in $\tau$, of copies of $G\otimes\psi^{\mathrm u}$, hence injective.

(iii) Apply \cref{app:PC1:lem27} over $B'=P^{\mathrm u}_{\mathcal P,\mathcal C,\mathcal B_3}[\tau]$ to the universal configuration without weights and the variables $\tau_{a,k}$.
The algebra $\mathfrak A/t\mathfrak A$ is the base change of the normalized universal law along $\psi^{\mathrm u}[\tau]$, and its rate is at most $n$.
By (ii) and \cref{src:2.5} the rate of the normalized universal law over $U^{\mathrm{nor,top}}$ is at most $n$.

(iv) Apply \cref{app:PC1:lem6} to the normalized universal law over $U^{\mathrm{nor,top}}\otimes k$, the homomorphism $\psi^{\mathrm u}[\tau]\otimes k$, which is injective by (i), and the algebra $\mathfrak A$ over $(P^{\mathrm u}_{\mathcal P,\mathcal C,\mathcal B_3}[\tau]\otimes k)[[t]]$ of \cref{app:PC1:lem27}.
\end{proof}

We now specialize to points on the quadrics $x_a^2-x_a=0$.
Let $1\le c<e$, let $\mathcal P_\square=\{x_1^2,\dots,x_c^2\}$, and let $\mathcal C_\square$ be the set of the monomials $x_jx_a^2$ with $j\le e$ and $a\le c$.
These are $ce$ distinct monomials, since no cubic monomial is divisible by two distinct squares, and the consequence minor of $(x_1^2,\dots,x_c^2)$ at $\mathcal C_\square$ is one.
So $U_{\mathcal P_\square,\mathcal C_\square}\otimes\F_p\ne0$ for every prime $p$.
The monomials of $\mathcal M_3$ are those of degree at most three in which each of $x_1,\dots,x_c$ occurs at most once.

\begin{lemma}\label{app:PC1:lem28}
Let $k$ be an algebraically closed field, $F^0_a=x_a^2-x_a$ for $a\le c$, $\mathcal Z=\{1,\dots,c\}$, and let $\xi^0_1,\dots,\xi^0_n\in k^e$ be points whose first $c$ coordinates lie in $\{0,1\}$.
Then (W1) and (W2) hold for the pivot choice $(\mathcal P_\square,\mathcal C_\square)$.
The tangent vectors at $\xi^0_v$ are the vectors whose first $c$ coordinates vanish, and
\[
\partial_{a,u}\xi^0_v=(1-2\xi^0_{v,a})\,u(\xi^0_v)\,\mathbf u_a ,
\]
where $\mathbf u_a$ is the $a$th standard basis vector of $k^e$.
Consequently condition (U4) says that the matrix with rows indexed by $(k,j)\in\mathcal B_3\times\mathcal O$, with one column for each pair $(v,i)$ with $v\le n$ and $c<i\le e$, with entry $((E^0)^{-1})_{k,v}\,\partial_iF_j(\xi^0_v)$, and with one column for each pair $(a,u)$, with entry
\begin{equation}\label{eq:PC1:booleancolumn}
\sum_{v=1}^n\bigl((E^0)^{-1}\bigr)_{k,v}\,\partial_aF_j(\xi^0_v)\,(1-2\xi^0_{v,a})\,u(\xi^0_v),
\end{equation}
has rank $(\nu-g)g$.
\end{lemma}

\begin{proof}
The partial derivative of $x_a^2-x_a$ with respect to $x_{a'}$ is $\delta_{aa'}(2x_a-1)$, which is $\pm1$ at the points, also in characteristic two.
So the Jacobian determinant with respect to $x_1,\dots,x_c$ is $\pm1$, and the tangent vectors are those whose first $c$ coordinates vanish.
The leading forms are the pivots, so (W2) holds as computed above.
By \eqref{eq:PC1:displacement}, $\partial_{a,u}\xi$ has free coordinates zero and $(2\xi_a-1)(\partial_{a,u}\xi)_a=-u(\xi)$; since $(2\xi_a-1)^2=1$ we get $(\partial_{a,u}\xi)_a=(1-2\xi_a)u(\xi)$.
The tangent vectors $\eta_v$ are combinations of the $\mathbf u_i$ with $i>c$, which gives the columns $(v,i)$, and the columns $(a,u)$ are the coefficients of $\sigma_{a,u}$.
\end{proof}

\begin{lemma}\label{app:PC1:lem29}
Let $g=3$ and let $(e,c)$ be one of $(6,1)$, $(6,2)$, $(7,1)$, $(8,1)$, with $\mathcal B_3$ given by
\[
\begin{aligned}
(6,1),(7,1)&:\ \{x_1x_2^2,\ x_1x_2x_3,\ x_1x_2x_4\},\qquad &(6,2)&:\ \{x_1x_2x_3,\ x_1x_2x_4,\ x_1x_2x_5\},\\
(8,1)&:\ \{x_1x_2^2,\ x_1x_2x_3,\ x_1x_2x_5\}.
\end{aligned}
\]
For every algebraically closed field $k$ there are points $\xi^0_1,\dots,\xi^0_n\in k^e$, with first $c$ coordinates in $\{0,1\}$, that together with the data of \cref{app:PC1:lem28} form a witness without weights for $(e,c,3)$ with $(\mathcal P_\square,\mathcal C_\square,\mathcal B_3)$.
\end{lemma}

The numbers involved are as follows.
\begin{center}
\begin{tabular}{@{}lcccc@{}}
\toprule
$(e,c)$ & $(6,1)$ & $(6,2)$ & $(7,1)$ & $(8,1)$\\
\midrule
$n$ & $30$ & $29$ & $38$ & $47$\\
$\nu-g$ & $47$ & $41$ & $74$ & $109$\\
matrix of (U4) & $141\times157$ & $123\times130$ & $222\times236$ & $327\times338$\\
\bottomrule
\end{tabular}
\end{center}

\begin{proof}
For each case there are two lists of $n$ points with integer coordinates, the first $c$ in $\{0,1\}$ and the others in $\{0,\dots,4\}$.
For each list the computation produces an integer matrix $W$ and a nonzero integer $d$ with $EW=dI$, so that $E^{-1}=W/d$.
With $W$ in place of $E^{-1}$ and $d\,\Theta=W E_{\mathcal O}$ in place of $\Theta$, the matrix of \cref{app:PC1:lem28} multiplied by $d^2$ has integer entries.
A square submatrix of full size is selected, its rows and columns are divided by their integer contents, whose product is $s$, and the determinant $v$ of the result is computed exactly.
Every prime $p\nmid dsv$ keeps $E$ invertible and the selected minor nonzero modulo $p$, so the list reduces to a witness over $\F_p$.
The greatest common divisors of the two integers $\abs{dsv}$ are
\[
2^{292}\,3^{10},\qquad 2^{282}\,3^{14},\qquad 2^{4323}\,3^{370}\,5^{7},\qquad 2^{6339}\,3^{21}
\]
for $(6,1)$, $(6,2)$, $(7,1)$, $(8,1)$ respectively.
For every prime in this list there is a list of points over the field with $16$, $27$ or $25$ elements, for $p=2,3,5$, with first $c$ coordinates in $\{0,1\}$, at which the matrix has rank $3(\nu-g)$, by exact elimination over that field.
\end{proof}

\begin{remark}\label{app:PC1:rem3}
The data of \cref{app:PC1:lem29} are in the files
\begin{itemize}
\item \texttt{continuation\_round46\_cert\_6\_1\_3.json}, \texttt{continuation\_round46\_cert\_6\_2\_3.json},
\item \texttt{continuation\_round46\_cert\_7\_1\_3.json}, \texttt{continuation\_round46\_cert\_8\_1\_3.json}
\end{itemize}
in the directory \texttt{29\_round45\_47\_point\_kernel\_sources} of the supplementary archive.
Each file gives $e$, $c$, $g$; the set $\mathcal B_3$, as positions in the list of the monomials of $\mathcal M_3$ ordered by degree and then lexicographically; the rank $3(\nu-g)$; for each of the two integer lists the points, the selected columns, $d$, $s$, $v$ and $\abs{dsv}$; the greatest common divisor with its factorization; and for each exceptional prime the field, encoded as in \cref{app:PC1:rem1}, the points and the selected columns.
According to the documentation in the archive, all determinants, greatest common divisors and factorizations were recomputed exactly; that the full rank was also confirmed for an equivalent matrix with $n(\nu-g)$ rows, built independently with arithmetic of dual numbers; and that the determinants were recomputed by a second exact routine for $e\le7$, while for $e=8$ one exact routine was used.
The computation establishes \cref{app:PC1:lem29} and nothing more.
\end{remark}

\begin{proof}[Proof of \cref{app:PC1:extra}]
Let $(e,c)$ be one of the four pairs and $g=3$.
By \cref{app:PC1:lem29}, for every prime field there is a witness without weights over its algebraic closure, with the data $\mathcal Z=\{1,\dots,c\}$, $(\mathcal P_\square,\mathcal C_\square)$ and $\mathcal B_3$, which do not depend on the characteristic.
By \cref{app:PC1:prop8} the normalized universal law has rate at most $n$ over $U^{\mathrm{nor,top}}$, and its base changes to algebraically closed fields are smoothable.
By \cref{app:PC1:lem25}, with $(\mathcal P_0,\mathcal C_0)=(\mathcal P_\square,\mathcal C_\square)$, the same holds for the universal law of every chart.
\Cref{app:PC1:prop1} gives the theorem.
\end{proof}

\subsection{From the charts to all structural laws}\label{sec:app:PC2}

\Cref{sec:app:PC1} proves \cref{src:15.3} for the structural laws with onto quadratic product and independent consequences.
In this subsection we pass from these laws to all structural laws.
This is the content of Steps 2 to 5 of the outline of the proof in \cref{sec:src:15.3}.
The compatible law incidence has to be shown irreducible over every algebraically closed field.
From this one deduces that its coordinate ring over $\Z$ is a domain which stays a domain modulo every prime number, and that the localization of this ring to a chart is additively pure.
The bound on the rate then descends from the chart to the universal law by \cref{src:2.5}.
Irreducibility rests on estimates of dimension, and \cref{src:15.3:lem1} supplies them only when $c+(g-1)e<C_e/e$.
A large part of this subsection treats, one at a time, the triples $(e,c,g)$ in the three ranges of the theorem for which this inequality fails.
At the end we deduce the assertion of the theorem on algebras whose geometric fibers are local, which is Step 6 of the outline.

\subsubsection{Notation and the main result}\label{sec:app:PC2:main}

We keep the notation of \cref{sec:src:15.1,sec:src:15.3}.
The embedding dimension is $e\ge1$, the top layer has rank $g\ge1$, there are $c$ quadratic relations, and
\[
h=D_e-c,\qquad b=ge,\qquad d_0=hD_e+g(C_e-ce)+gD_e .
\]
We assume $0\le c<D_e$ throughout, so that $h\ge1$.
Over an algebraically closed field $k$ we write $S=k[x_1,\dots,x_e]$, with part $S_d$ of degree $d$, and $W=k^h$, $L=k^g$.
The compatible law incidence over $k$ consists of the triples $(\beta,\mu,\tau)$ with $\beta\in\Hom(S_2,W)$, $\mu\in\Hom(W,\Hom(S_1,L))$ and $\tau\in\Hom(S_2,L)$ for which the cubic array $\mu\beta$ is symmetric.
We denote it by $X$, and we call its points laws.
The pairing $\mu$ of a law is deficient if its rank is less than $b$.
The image of $\mu$ is a subspace of $\Hom(S_1,L)$.
As in \cref{sec:src:15.3}, its annihilator $H$ lies in the dual space $S_1\otimes k^g$, where $k^g$ stands for the dual of $L$; it has dimension $q=b-\rank\mu$, and $B(H)=\dim(S_2H)$.
An element of $S_d\otimes k^g$ is a vector $(\eta_1,\dots,\eta_g)$ of $g$ forms of degree $d$, and we call the $g$ positions the outputs.

As in the proof of \cref{src:15.3:lem1} we put
\[
\varphi(a)=C_e-\binom{e-a+2}{3}\qquad(0\le a\le e).
\]
This is the number of monomials of degree three that are divisible by at least one of $a$ given variables.
It is also the dimension of $S_2A$ for every subspace $A\subseteq S_1$ of dimension $a$, because a linear change of coordinates turns $A$ into the span of $x_1,\dots,x_a$.
We have $\varphi(0)=0$, $\varphi(1)=D_e$, $\varphi(e-1)=C_e-1$ and $\varphi(e)=C_e$, and the increments
\begin{equation}\label{eq:PC2:increments}
\varphi(a+1)-\varphi(a)=\binom{e-a+1}{2}\qquad(0\le a<e)
\end{equation}
decrease when $a$ grows.
For an integer $q\ge0$, written as $q=ve+t$ with $0\le t<e$, we put
\[
p(q)=vC_e+\varphi(t).
\]
With this notation \cref{src:15.3:lem1}(ii) says that $B(H)\ge p(\dim H)$ for every subspace $H$ of $S_1\otimes k^g$, whatever the number $g$ of outputs.
For $q\le e$ we have $p(q)=\varphi(q)$.

For $1\le q\le b$ let $\operatorname{Gr}(q,b)$ be the Grassmannian of the subspaces of dimension $q$ of $S_1\otimes k^g$.
It is an irreducible projective variety of dimension $q(b-q)$.
A subset of a variety is constructible if it is a finite union of locally closed subsets.
The dimension of a constructible set is the dimension of its closure.
Its codimension in an irreducible variety is the dimension of the variety minus its own dimension, and we give the empty set the codimension $+\infty$.
A finite union of constructible sets of dimension less than $d$ has dimension less than $d$.

\Cref{src:15.3:lem1}(i) bounds the dimension of the set of laws whose annihilator $H$ lies in a given locus of the Grassmannian.
The bound is smaller than $d_0$ when $B(H)$, increased by the codimension of the locus, exceeds the number $q(c+b-q)$.
We give this condition a name.

\begin{definition}\label{app:PC2:def1}
Let $1\le q\le b$ and put
\[
\theta_q=q(c+b-q).
\]
A constructible subset $Z$ of $\operatorname{Gr}(q,b)$ satisfies the strict estimate if
\[
B(H)+\codim Z>\theta_q\qquad\text{for every }H\in Z .
\]
The strict estimate holds for $q$ if $\operatorname{Gr}(q,b)$ is a finite union of constructible subsets that satisfy it.
It holds for the triple $(e,c,g)$ if it holds for every $q$ with $1\le q\le b$.
\end{definition}

The number $\theta_q$ depends on $c$ and $g$ as well; they will be clear from the context.
In the proof of \cref{src:15.3:lem1}(iii) the single set $Z=\operatorname{Gr}(q,b)$, of codimension zero, satisfies the strict estimate for every $q$.
In the other cases the Grassmannian has to be cut into several pieces: on some of them $B(H)$ is larger than its general lower bound $p(q)$, and the others have positive codimension.

The next theorem is the main result of this subsection.
It contains Step 2 of the outline for all triples of \cref{src:15.3}, and with it the estimates of dimension announced in Step 5.
Its five classes exhaust the ranges (a), (b), (c) of \cref{src:15.3}, and \cref{tab:PC2:cases} in \cref{sec:app:PC2:proofs} lists them by $g$, $c$ and $e$.

\begin{theorem}\label{app:PC2:exceptions}
Let $(e,c,g)$ be a triple in one of the ranges (a), (b), (c) of \cref{src:15.3}, and let $k$ be an algebraically closed field.
Then the compatible law incidence over $k$ is irreducible of dimension $d_0$.
More precisely, the triple belongs to one of the following five classes, and the properties stated for its class hold.
\begin{enumerate}[label=(\roman*)]
\item The triples with $c+(g-1)e<C_e/e$.
For $g=2$ these are the triples of range (a) with $(e-1)(e-2)>6c$, namely $c=0$ and $e\ge3$, or $c=1$ and $e\ge5$, or $c=2$ and $e\ge6$, or $3\le c\le6$ and $e\ge2c$.
For $g=3$ and $c=0$ they are the triples with $e\ge9$.
In this class $h\ge ge$ and the strict estimate holds for $(e,c,g)$, by \cref{src:15.3:lem1}.
\item The triples $(4,1,2)$ and $(5,2,2)$.
Here $c+(g-1)e=C_e/e$ and $h\ge ge$, and the strict estimate holds for $(e,c,g)$, by \cref{app:PC2:equality}.
\item The nine triples
\[
(4,2,2),\ \ (5,0,3),\ \ (6,0,3),\ \ (7,0,3),\ \ (8,0,3),\ \ (6,1,3),\ \ (6,2,3),\ \ (7,1,3),\ \ (8,1,3).
\]
Here $c+(g-1)e>C_e/e$ and $h\ge ge$, and the strict estimate holds for $(e,c,g)$.
\item The six triples
\[
(2,0,2),\quad(2,0,3),\quad(3,0,3),\quad(4,0,3),\quad(2,1,2),\quad(3,1,2).
\]
Here $h<ge$, so that every pairing is deficient.
The laws with onto quadratic product form an irreducible open subset of the incidence, of dimension $d_0$, and the other laws lie in finitely many constructible subsets of dimension smaller than $d_0$.
\item The triples with $e=1$, that is, $c=0$ and $g=2$ or $g=3$.
Here there are no associativity equations, and the incidence is an affine space of dimension $d_0=1+2g$.
\end{enumerate}
In the classes (i), (ii) and (iii) the laws whose pairing has full rank $b$ form an irreducible open subset of the incidence, of dimension $d_0$, and the laws with deficient pairing lie in finitely many constructible subsets of dimension smaller than $d_0$.
\end{theorem}

The proof of \cref{app:PC2:exceptions} is completed in \cref{sec:app:PC2:proofs}.
The text before it is organized as follows.
\Cref{sec:app:PC2:scheme} writes the incidence as a scheme over $\Z$, defined by $g(eD_e-C_e)$ equations, and shows that every structural law is a base change of the universal law over its coordinate ring.
\Cref{sec:app:PC2:criteria} proves two criteria for the irreducibility of the incidence over a field.
The first uses the strata of the pairing and is the argument of Step 2 of the outline.
The second uses the strata of the quadratic product; it is needed when $h<ge$, where no pairing has full rank.
\Cref{sec:app:PC2:descent} deduces from irreducibility the integrality statements of Step 3, constructs a chart that is nonempty in every characteristic, and proves the purity and the descent of Step 4.
\Cref{sec:app:PC2:bounds} collects lower bounds for $B(H)$ and for the codimension of loci in the Grassmannian, and settles the case $c+(g-1)e=C_e/e$ in \cref{app:PC2:equality}.
\Cref{sec:app:PC2:tables,sec:app:PC2:three} prove the strict estimate for the nine triples of class (iii), and \cref{sec:app:PC2:small} treats the class (iv).
After the proof of \cref{app:PC2:exceptions}, \cref{sec:app:PC2:fibers} carries out Step 6 of the outline.
All arguments are valid in every characteristic.
The cubic forms are polynomials in the usual sense, and no coefficient is divided by an integer.

\subsubsection{The incidence over the integers}\label{sec:app:PC2:scheme}

Step 2 of the outline counts the equations of the incidence over a field.
Steps 3 and 4 compare all characteristics, and for this the same equations are needed over $\Z$.
We write them down and derive two consequences: a universal law, of which every structural law is a base change, and a lower bound for the dimension of every component of the incidence.

Let $V_\Z$, $W_\Z$, $L_\Z$ be free $\Z$-modules with bases $x_1,\dots,x_e$, then $w_1,\dots,w_h$, and $\ell_1,\dots,\ell_g$.
The monomials of degree $d$ in $x_1,\dots,x_e$ form a basis of the module $S_{d,\Z}$ of forms of degree $d$ with integer coefficients.
A structural law on these modules is given by its products
\begin{equation}\label{eq:PC2:law}
x_ix_j=\sum_{s=1}^{h}\beta^s_{ij}\,w_s+\sum_{t=1}^{g}\tau^t_{ij}\,\ell_t\quad(i\le j),\qquad
x_iw_s=\sum_{t=1}^{g}\mu^t_{si}\,\ell_t ,
\end{equation}
all other products of two elements of the bases being zero.
For a quadratic monomial $Q=x_ix_j$ we also write $\beta^s_Q$ for $\beta^s_{ij}$.
Let $P$ be the polynomial ring over $\Z$ in the variables $\beta^s_{ij}$, $\mu^t_{si}$ and $\tau^t_{ij}$.
The number of variables is
\[
\nu=hD_e+hge+gD_e .
\]

The multiplication map $S_{1,\Z}\otimes S_{2,\Z}\to S_{3,\Z}$ sends the basis element $x_i\otimes Q$, with $Q$ a quadratic monomial, to the cubic monomial $x_iQ$.
An element $\sum a_{i,Q}\,x_i\otimes Q$ lies in its kernel if and only if, for every cubic monomial $T$, the coefficients $a_{i,Q}$ with $x_iQ=T$ have sum zero.
For every cubic monomial $T$ choose one factorization $T=x_{i(T)}Q(T)$, say with $i(T)$ the least index of a variable that divides $T$.
The differences
\[
x_i\otimes Q-x_{i(T)}\otimes Q(T),\qquad x_iQ=T,\quad i\ne i(T),
\]
then form a basis of the kernel, which we denote by $N_\Z$.
There are $eD_e$ basis elements $x_i\otimes Q$ and $C_e$ cubic monomials, so $N_\Z$ is free of rank $eD_e-C_e$.
For a basis element $n=x_i\otimes Q-x_{i'}\otimes Q'$ of $N_\Z$ and an index $t$ with $1\le t\le g$ put
\begin{equation}\label{eq:PC2:equations}
F_{n,t}=\sum_{s=1}^{h}\bigl(\beta^s_Q\,\mu^t_{si}-\beta^s_{Q'}\,\mu^t_{si'}\bigr)\in P .
\end{equation}
These are
\[
m=g(eD_e-C_e)
\]
polynomials.
Let $I\subseteq P$ be the ideal that they generate and put
\[
R=P/I .
\]
Since $h=D_e-c$ and $b=ge$, we have
\begin{equation}\label{eq:PC2:nu-m}
\nu-m=hD_e+gD_e+ge(h-D_e)+gC_e=hD_e+g(C_e-ce)+gD_e=d_0 .
\end{equation}

Over a ring $A$, coefficients $\beta^s_{ij}$, $\mu^t_{si}$, $\tau^t_{ij}$ in $A$ define by \eqref{eq:PC2:law} a commutative product on $A1\oplus V_A\oplus W_A\oplus L_A$ that satisfies the inclusions of \cref{src:15.1:def1}.
For $x_i$ and a quadratic monomial $Q=x_jx_l$ the triple product $(x_jx_l)x_i$ equals $\sum_t\sum_s\beta^s_Q\mu^t_{si}\,\ell_t$.
By \cref{sec:src:15.1} the product is associative if and only if this expression depends only on the cubic monomial $x_iQ$, that is, if and only if the linear map
\begin{equation}\label{eq:PC2:contraction}
S_{1,A}\otimes S_{2,A}\to L_A,\qquad x_i\otimes Q\longmapsto\sum_{t}\sum_{s}\beta^s_Q\,\mu^t_{si}\,\ell_t ,
\end{equation}
vanishes on the kernel $N_A=N_\Z\otimes A$ of the multiplication map.
The coordinates of its values on the basis of $N_\Z$ are the values of the polynomials $F_{n,t}$.
So the coefficients define a structural law if and only if all $F_{n,t}$ vanish.
In particular the images of the variables in $R$ define a structural law over $R$, which we call the universal law.

\begin{lemma}\label{app:PC2:lem1}
Let $A$ be a nonzero commutative ring and let $C=A1\oplus V\oplus W\oplus L$ be a structural law of type $(1,e,h,g)$ over $A$.
After a choice of bases of $V$, $W$ and $L$, there is a unique ring homomorphism $R\to A$ such that $C$ is the base change of the universal law.
The multiplication tensor of $C$ of any fixed order is then the base change of the multiplication tensor of the same order of the universal law, and its asymptotic rank over $A$ is at most the asymptotic rank of the latter over $R$.
\end{lemma}

\begin{proof}
The layers of a structural law are free by definition, so bases exist.
In these bases the products of $C$ have the form \eqref{eq:PC2:law} with coefficients in $A$, by the inclusions $VV\subseteq W\oplus L$, $VW\subseteq L$, $W^2=0$ and $L(V\oplus W\oplus L)=0$.
The coefficients define a homomorphism $P\to A$.
The law is associative, so all $F_{n,t}$ map to zero, and the homomorphism factors through $R$.
It is unique because the images of the variables are prescribed.
The entries of a multiplication tensor are polynomials with integer coefficients in the structure constants, so the tensor of $C$ is the base change of that of the universal law.
A decomposition of a power of a tensor into pure tensors remains one after base change.
Hence base change does not increase the asymptotic rank, as in the first lines of the proof of \cref{src:2.4}.
\end{proof}

Now let $k$ be an algebraically closed field and put $P_k=P\otimes k$, $I_k=IP_k$ and $R_k=R\otimes k=P_k/I_k$.
The points of $\Spec R_k$ with coordinates in $k$ are the triples $(\beta,\mu,\tau)$ of \cref{sec:app:PC2:main} for which the polynomials $F_{n,t}$ vanish.
By the discussion above this is the compatible law incidence $X$, a closed subset of the affine space of dimension $\nu$.
We call $\Spec R_k$ the incidence scheme.
Its underlying variety is $X$, but we do not know yet that $R_k$ is reduced.

For $\beta\in\Hom(S_2,W)$ and $\mu\in\Hom(W,\Hom(S_1,L))$ we write
\[
\langle\mu\beta\rangle\colon S_1\otimes S_2\to L,\qquad x\otimes Q\longmapsto\mu(\beta(Q))(x),
\]
for the map \eqref{eq:PC2:contraction}, and $N=N_\Z\otimes k$ for the kernel of the multiplication map $S_1\otimes S_2\to S_3$.
The space $\Hom(N,L)$ has dimension $m$.
A triple $(\beta,\mu,\tau)$ is a law if and only if $\langle\mu\beta\rangle$ vanishes on $N$.
Equivalently, there is a linear map $\Phi\colon S_3\to L$ with $\mu(\beta(Q))(x)=\Phi(xQ)$ for all $x\in S_1$ and $Q\in S_2$.
This $\Phi$ is the cubic array of the law.

We say that a law is a smooth point of the incidence scheme if the differentials of the $m$ polynomials $F_{n,t}$ at this point are linearly independent.

\begin{lemma}\label{app:PC2:lem2}
Let $k$ be an algebraically closed field.
\begin{enumerate}[label=(\roman*)]
\item Every irreducible component of $X$ has dimension at least $d_0$.
\item If a law is a smooth point of the incidence scheme, then the local ring of $R_k$ at this point is a regular local ring of dimension $d_0$.
In particular it is a domain.
\end{enumerate}
\end{lemma}

\begin{proof}
(i) The components of $X$ correspond to the minimal primes of $I_k$.
The ideal $I_k$ is generated by $m$ elements, so each of its minimal primes has height at most $m$, by Krull's height theorem \cite{Stacks}.
For a prime $\mathfrak p$ of the polynomial ring $P_k$ in $\nu$ variables over a field, the dimension of $P_k/\mathfrak p$ is $\nu$ minus the height of $\mathfrak p$.
Hence every component has dimension at least $\nu-m$, which is $d_0$ by \eqref{eq:PC2:nu-m}.

(ii) Let $\mathfrak m_x$ be the maximal ideal of $P_k$ at the point $x$, and let $O$ be the local ring of $R_k$ at $x$, the quotient of the localization of $P_k$ at $\mathfrak m_x$ by the ideal generated by the $F_{n,t}$.
Let $\mathfrak n$ be its maximal ideal.
The space $\mathfrak m_x/\mathfrak m_x^2$ has dimension $\nu$, and the class of a polynomial that vanishes at $x$ is its differential at $x$.
The space $\mathfrak n/\mathfrak n^2$ is the quotient of $\mathfrak m_x/\mathfrak m_x^2$ by the span of the classes of the $F_{n,t}$.
These classes are independent by hypothesis, so $\mathfrak n/\mathfrak n^2$ has dimension $\nu-m=d_0$.
The dimension of $O$ is the largest dimension of a component of $X$ through $x$, which is at least $d_0$ by (i), and the dimension of a Noetherian local ring is at most its embedding dimension.
So the two numbers are equal to $d_0$, and $O$ is regular and a domain by \cref{src:3.6}(iv).
\end{proof}

\subsubsection{Two criteria for irreducibility}\label{sec:app:PC2:criteria}

In this part $k$ is a fixed algebraically closed field.
By \cref{app:PC2:lem2} every component of the incidence $X$ has dimension at least $d_0$.
So $X$ is irreducible as soon as it has a nonempty irreducible open subset whose complement is covered by finitely many sets of dimension smaller than $d_0$.
We apply this in two ways.
In the first the open subset consists of the laws whose pairing has full rank, and the complement is cut into strata according to the annihilator $H$ of the image of the pairing.
This is Step 2 of the outline.
In the second the open subset consists of the laws with onto quadratic product, and the complement is cut into strata according to the kernel of the quadratic product.

\begin{lemma}\label{app:PC2:lem3}
Let $U$ be a nonempty irreducible open subset of $X$ such that $X\setminus U$ is contained in a finite union of constructible subsets of $X$ of dimension smaller than $d_0$.
Then $X$ is irreducible, and $U$ is dense in $X$.
\end{lemma}

\begin{proof}
Let $Y$ be an irreducible component of $X$.
Its dimension is at least $d_0$ by \cref{app:PC2:lem2}(i), so $Y$ is not contained in $X\setminus U$.
Hence $Y\cap U$ is a nonempty open subset of $Y$, and it is dense in $Y$ because $Y$ is irreducible.
It follows that $Y$ is contained in the closure of $U$.
This closure is an irreducible closed subset of $X$, and $Y$ is a maximal one, so $Y$ is the closure of $U$.
Since $Y$ was an arbitrary component, $X$ is the closure of $U$.
\end{proof}

We describe the two open subsets.
Both are vector bundles over an open subset of an affine space, and on both the equations of the incidence have independent differentials.

\begin{lemma}\label{app:PC2:lem4}
Suppose $h\ge b$.
The laws whose pairing has rank $b$ form a nonempty open subset $X^{\mathrm{full}}$ of $X$.
It is irreducible of dimension $d_0$, and each of its points is a smooth point of the incidence scheme.
\end{lemma}

\begin{proof}
Let $\mathcal U$ be the set of surjective linear maps $W\to\Hom(S_1,L)$.
It is open in the affine space of all pairings, and it is not empty because $h\ge b$.
So it is irreducible of dimension $hb$.
For $\mu\in\mathcal U$ consider the linear map
\[
a_\mu\colon\Hom(S_2,W)\to\Hom(N,L),\qquad\beta\longmapsto\langle\mu\beta\rangle|_N .
\]
It is surjective.
Indeed, let $\psi\colon N\to L$ be linear and extend it to a linear map $S_1\otimes S_2\to L$.
The extension is the same thing as a linear map $\psi'\colon S_2\to\Hom(S_1,L)$.
Since $\mu$ is onto, there is $\beta\colon S_2\to W$ with $\mu\beta=\psi'$, and then $a_\mu(\beta)=\psi$.

The entries of a matrix of $a_\mu$ are linear functions of $\mu$.
The pairs $(\mu,\beta)$ with $\mu\in\mathcal U$ and $a_\mu(\beta)=0$ therefore form the kernel of a surjective map of trivial vector bundles over $\mathcal U$.
This kernel is a vector bundle of rank $hD_e-m$, hence an irreducible variety of dimension $hb+hD_e-m$.
The set $X^{\mathrm{full}}$ is the product of this variety and of the affine space $\Hom(S_2,L)$ of the top corrections.
So it is irreducible of dimension $hb+hD_e-m+gD_e=\nu-m=d_0$.

Let $(\beta,\mu,\tau)$ be a point of $X^{\mathrm{full}}$.
The map $(\beta',\mu')\mapsto\langle\mu'\beta'\rangle|_N$ is bilinear, so its partial differential at this point in the directions of the quadratic product is $a_\mu$.
The coordinates of this map are the polynomials $F_{n,t}$ of \eqref{eq:PC2:equations}.
Since $a_\mu$ maps onto the space $\Hom(N,L)$ of dimension $m$, the differentials of the $F_{n,t}$ at the point are linearly independent.
\end{proof}

In \cref{sec:src:15.3} the laws with onto quadratic product and independent consequences are called the charts.
Over the field $k$ the condition of independent consequences of \cref{src:15.1:def2} says that the multiplication map $S_1\otimes\ker\beta\to S_3$ is injective.

\begin{lemma}\label{app:PC2:lem5}
Let $X^{\mathrm{ch}}$ be the set of the laws in $X$ with onto quadratic product and independent consequences.
\begin{enumerate}[label=(\roman*)]
\item $X^{\mathrm{ch}}$ is open in $X$.
\item Each point of $X^{\mathrm{ch}}$ is a smooth point of the incidence scheme.
\item If $X^{\mathrm{ch}}$ is not empty, it is irreducible of dimension $d_0$.
\item If $c\le e$, then $X^{\mathrm{ch}}$ is not empty.
\item If $c\le1$, then $X^{\mathrm{ch}}$ consists of all laws with onto quadratic product.
\end{enumerate}
\end{lemma}

\begin{proof}
(i) Let $J$ be a set of $h$ quadratic monomials and let $\delta_J$ be the minor of the matrix of $\beta$ on the columns that belong to $J$.
The quadratic product is onto if and only if $\delta_J\ne0$ for some $J$.
On the open set $\delta_J\ne0$ the restriction of $\beta$ to the span of $J$ is an isomorphism onto $W$.
For each of the $c$ quadratic monomials $M\notin J$ there are then unique scalars $\alpha_{M',M}$, with $M'\in J$, such that
\begin{equation}\label{eq:PC2:relations}
Q_M=M-\sum_{M'\in J}\alpha_{M',M}\,M'
\end{equation}
lies in $\ker\beta$, and the $Q_M$ form a basis of $\ker\beta$.
By Cramer's rule the $\alpha_{M',M}$ are quotients of polynomials in the coefficients of $\beta$ by $\delta_J$.
The consequences are independent if and only if the $ce$ cubic forms $x_iQ_M$ are linearly independent, that is, if and only if some minor of size $ce$ of their coefficient matrix is not zero.
These minors are regular functions on the set $\delta_J\ne0$.
So $X^{\mathrm{ch}}$ is the intersection of $X$ with an open set of triples.

(ii) Let $(\beta,\mu,\tau)$ be a point of $X^{\mathrm{ch}}$.
The partial differential of $(\beta',\mu')\mapsto\langle\mu'\beta'\rangle|_N$ at this point in the directions of the pairing is the linear map
\[
a'_\beta\colon\Hom(W,\Hom(S_1,L))\to\Hom(N,L),\qquad\mu'\longmapsto\langle\mu'\beta\rangle|_N .
\]
We show that it is surjective; as in the proof of \cref{app:PC2:lem4} this gives the assertion.
A pairing $\mu'$ is the same thing as a linear map $\widetilde\mu'\colon S_1\otimes W\to L$, namely $\widetilde\mu'(x\otimes w)=\mu'(w)(x)$, and $\langle\mu'\beta\rangle=\widetilde\mu'\circ(\id\otimes\beta)$.
The kernel of $\id\otimes\beta\colon S_1\otimes S_2\to S_1\otimes W$ is $S_1\otimes\ker\beta$.
Its intersection with $N$ is the kernel of the multiplication map $S_1\otimes\ker\beta\to S_3$, which is zero because the consequences are independent.
So $\id\otimes\beta$ is injective on $N$.
Every linear map $N\to L$ is therefore of the form $\widetilde\mu'\circ(\id\otimes\beta)|_N$ for some $\widetilde\mu'$.

(iii) Let $\mathcal O$ be the set of the onto maps $\beta\colon S_2\to W$ with independent consequences.
By the proof of (i) it is open in the affine space $\Hom(S_2,W)$, and it is not empty when $X^{\mathrm{ch}}$ is not empty.
So it is irreducible of dimension $hD_e$.
By the proof of (ii) the map $a'_\beta$ is onto for every $\beta\in\mathcal O$, and its matrix depends linearly on $\beta$.
The pairs $(\beta,\mu)$ with $\beta\in\mathcal O$ and $a'_\beta(\mu)=0$ thus form a vector bundle over $\mathcal O$ of rank $hb-m$.
Multiplying with the affine space of the top corrections we find that $X^{\mathrm{ch}}$ is irreducible of dimension $hD_e+hb-m+gD_e=d_0$.

(iv) Let $c\le e$.
Let $J$ consist of the quadratic monomials other than $x_1^2,\dots,x_c^2$, and number them $M_1,\dots,M_h$.
Define $\beta$ by $\beta(M_s)=w_s$ and $\beta(x_a^2)=0$ for $1\le a\le c$, and take $\mu=0$ and $\tau=0$.
This is a law, because $\langle\mu\beta\rangle=0$.
Its quadratic product is onto, with kernel spanned by $x_1^2,\dots,x_c^2$.
The consequences are the $ce$ cubic forms $x_ix_a^2$ with $1\le i\le e$ and $1\le a\le c$.
They are monomials, and they are distinct: in $x_ix_a^2$ the variable $x_a$ is the only one with exponent at least two.
Distinct monomials are linearly independent over every field.
So the law belongs to $X^{\mathrm{ch}}$.

(v) If $c=0$, an onto quadratic product is bijective and there is nothing to prove.
If $c=1$, the kernel of an onto quadratic product is spanned by one nonzero quadratic form $Q$, and $x\mapsto xQ$ is injective on $S_1$ because $S$ is a domain.
\end{proof}

We turn to the complements of the two open subsets.
For the first, \cref{src:15.3:lem1}(i) bounds the dimension of a stratum on which $B(H)$ is constant.
We restate it for constructible subsets of the Grassmannian.

\begin{lemma}\label{app:PC2:lem6}
Let $1\le q\le b$ and let $Z$ be a constructible subset of $\operatorname{Gr}(q,b)$.
The laws whose pairing has rank $b-q$ and for which the annihilator $H$ of the image of the pairing lies in $Z$ form a constructible subset $X_Z$ of $X$.
If $Z$ satisfies the strict estimate of \cref{app:PC2:def1}, then $\dim X_Z<d_0$.
\end{lemma}

\begin{proof}
The laws whose pairing has rank $b-q$ form a locally closed subset of $X$, and the annihilator of the image of the pairing defines a morphism from it to $\operatorname{Gr}(q,b)$.
The set $X_Z$ is the inverse image of $Z$, hence constructible.

Near a given point of $\operatorname{Gr}(q,b)$ the subspace $H$ has a basis whose coordinates are regular functions, and $B(H)$ is the rank of the matrix formed by the coordinates of the products of the quadratic monomials with the vectors of this basis.
So for every integer $B_0$ the set of the $H$ with $B(H)\le B_0$ is closed.
It follows that the sets $Z_{B_0}$ of the $H\in Z$ with $B(H)=B_0$ are constructible.
Finitely many of them are not empty, their union is $Z$, and each has codimension at least $\codim Z$.
By \cref{src:15.3:lem1}(i), applied to $Z_{B_0}$,
\[
\dim X_{Z_{B_0}}\le d_0-B_0+\theta_q-\codim Z_{B_0}\le d_0-\bigl(B_0+\codim Z-\theta_q\bigr).
\]
If $Z$ satisfies the strict estimate and $Z_{B_0}$ is not empty, the number in parentheses is positive.
So $X_Z$, the union of the sets $X_{Z_{B_0}}$, has dimension smaller than $d_0$.
\end{proof}

\begin{proposition}\label{app:PC2:prop1}
Suppose that $h\ge b$ and that the strict estimate holds for the triple $(e,c,g)$.
Then $X$ is irreducible of dimension $d_0$.
The laws whose pairing has full rank form a dense open subset, and the laws with deficient pairing lie in finitely many constructible subsets of dimension smaller than $d_0$.
\end{proposition}

\begin{proof}
For each $q$ with $1\le q\le b$ the Grassmannian $\operatorname{Gr}(q,b)$ is, by hypothesis, a finite union of constructible subsets $Z$ that satisfy the strict estimate.
A law with deficient pairing has a pairing of rank $b-q$ for one such $q$, and its annihilator lies in one of these sets $Z$.
So the complement of $X^{\mathrm{full}}$ is the union of finitely many sets $X_Z$, each of dimension smaller than $d_0$ by \cref{app:PC2:lem6}.
By \cref{app:PC2:lem4} the set $X^{\mathrm{full}}$ is a nonempty irreducible open subset of dimension $d_0$.
\Cref{app:PC2:lem3} shows that $X$ is irreducible and that $X^{\mathrm{full}}$ is dense, so that $\dim X=d_0$.
\end{proof}

When $h<b$ no pairing has full rank, and \cref{app:PC2:prop1} does not apply.
In this case we cut the incidence according to the quadratic product.
For a subspace $K\subseteq S_2$ put
\[
S(K)=\dim(S_1K),
\]
the dimension of the space of cubic forms spanned by the products of the elements of $K$ with the variables.
For $1\le k\le h$ let $\operatorname{Gr}(c+k,S_2)$ be the Grassmannian of the subspaces of $S_2$ of dimension $c+k$; its dimension is $(c+k)(h-k)$.
A quadratic product of rank $h-k$ has a kernel of dimension $D_e-(h-k)=c+k$.
The next lemma is the analogue of \cref{src:15.3:lem1}(i) for these strata.

\begin{lemma}\label{app:PC2:lem7}
Let $1\le k\le h$, let $Y$ be a constructible subset of $\operatorname{Gr}(c+k,S_2)$, and let $S_0$ be an integer with $S(K)\ge S_0$ for every $K\in Y$.
The laws whose quadratic product has rank $h-k$ and kernel in $Y$ form a constructible subset of $X$ of dimension at most
\[
d_0-\Bigl(k(c+k)-g\bigl(e(c+k)-S_0\bigr)+\codim Y\Bigr).
\]
\end{lemma}

\begin{proof}
The set is constructible because the kernel of the quadratic product defines a morphism from the locally closed set of the laws with quadratic product of rank $h-k$ to the Grassmannian.

Fix $K\in Y$.
The quadratic products with kernel $K$ are the injective linear maps $S_2/K\to W$.
The space $S_2/K$ has dimension $h-k$, so they depend on $h(h-k)$ parameters.
With the $(c+k)(h-k)-\codim Y$ parameters for $K$ this gives
\[
(h-k)(h+c+k)-\codim Y=(h-k)(D_e+k)-\codim Y
\]
parameters for the quadratic product.

Let $\beta$ be such a product and let $(\beta,\mu,\tau)$ be a law, with cubic array $\Phi\colon S_3\to L$.
For $Q\in K$ and $x\in S_1$ we have $\Phi(xQ)=\mu(\beta(Q))(x)=0$, so $\Phi$ vanishes on $S_1K$.
The cubic arrays with this property form a space of dimension $g(C_e-S(K))$, which is at most $g(C_e-S_0)$.
Conversely let $\Phi$ be such an array.
The rule $\mu(\beta(Q))=\Phi(Q\,\cdot\,)$ defines $\mu$ on the image of $\beta$ without ambiguity, because $\beta(Q)=\beta(Q')$ implies $Q-Q'\in K$.
On a complement of the image of $\beta$ in $W$, which has dimension $k$, the pairing is an arbitrary linear map to $\Hom(S_1,L)$ and contributes $kb=kge$ parameters.
Every compatible pairing arises in this way from one array and one such map.
The top corrections contribute $gD_e$ parameters.

The set of the lemma has therefore dimension at most
\[
(h-k)(D_e+k)-\codim Y+g(C_e-S_0)+kge+gD_e .
\]
We subtract this number from $d_0=hD_e+g(C_e-ce)+gD_e$.
Since $hD_e-(h-k)(D_e+k)=k(D_e-h+k)=k(c+k)$, the difference is
\[
k(c+k)+\codim Y-gce+gS_0-gek=k(c+k)-g\bigl(e(c+k)-S_0\bigr)+\codim Y .\qedhere
\]
\end{proof}

\begin{proposition}\label{app:PC2:prop2}
Suppose that $c\le1$ and that, for every $k$ with $1\le k\le h$, the Grassmannian $\operatorname{Gr}(c+k,S_2)$ is a finite union of constructible subsets $Y$ with
\begin{equation}\label{eq:PC2:quad-estimate}
k(c+k)+g\,S(K)+\codim Y>ge(c+k)\qquad\text{for every }K\in Y .
\end{equation}
Then $X$ is irreducible of dimension $d_0$.
The laws with onto quadratic product form a dense open subset, and the other laws lie in finitely many constructible subsets of dimension smaller than $d_0$.
\end{proposition}

\begin{proof}
By \cref{app:PC2:lem5}(iii), (iv) and (v) the laws with onto quadratic product form a nonempty irreducible open subset of $X$ of dimension $d_0$; here $c\le1\le e$.
A law whose quadratic product is not onto has a quadratic product of rank $h-k$ for some $k$ with $1\le k\le h$, and its kernel lies in one of the sets $Y$ of the hypothesis.
As in the proof of \cref{app:PC2:lem6}, the function $K\mapsto S(K)$ is the rank of a matrix whose entries are regular functions locally on the Grassmannian, so each $Y$ is the union of finitely many constructible subsets $Y'$ on which $S(K)$ is constant, each of codimension at least $\codim Y$.
By \cref{app:PC2:lem7}, applied to $Y'$ with $S_0$ the value of $S$ on $Y'$, and by \eqref{eq:PC2:quad-estimate}, the corresponding laws form a set of dimension smaller than $d_0$.
\Cref{app:PC2:lem3} gives the assertions.
\end{proof}

\subsubsection{Integrality and descent}\label{sec:app:PC2:descent}

We now assume that the incidence is irreducible over every algebraically closed field and deduce Steps 3 and 4 of the outline.
The hypothesis $c\le e$ of the next proposition holds in all three ranges of \cref{src:15.3}.
It provides a law with onto quadratic product and independent consequences that is defined over $\Z$, namely the law of \cref{app:PC2:lem5}(iv), whose quadratic relations are the squares $x_1^2,\dots,x_c^2$.

\begin{proposition}\label{app:PC2:prop3}
Let $e,g\ge1$ and $0\le c\le e$ with $c<D_e$, and put $h=D_e-c$ and $n=1+e+h+g$.
Suppose that the compatible law incidence over $k$ is irreducible for every algebraically closed field $k$.
\begin{enumerate}[label=(\roman*)]
\item For every algebraically closed field $k$ the ring $R_k=R\otimes k$ is a domain of dimension $d_0$.
\item The ring $R$ is a domain, its additive group is torsion-free, and $R/pR$ is a domain for every prime number $p$.
\item There is an element $\Delta\in R$ with the following two properties.
Its image in $R/pR$ is not zero for any prime number $p$.
If $A$ is a ring and $R\to A$ a homomorphism that maps $\Delta$ to a unit, then the structural law over $A$ obtained from the universal law has onto quadratic product and independent consequences.
\item The homomorphism $R\to R[1/\Delta]$ is injective and additively pure.
\item Suppose that every structural law of type $(1,e,h,g)$ with onto quadratic product and independent consequences, over every nonzero commutative ring, has optimal multiplication rate.
Then every structural law of type $(1,e,h,g)$ over every nonzero commutative ring has optimal multiplication rate.
\item Suppose that over every algebraically closed field the laws of type $(1,e,h,g)$ with onto quadratic product and independent consequences are smoothable.
Then every field law of type $(1,e,h,g)$ is geometrically smoothable.
\end{enumerate}
\end{proposition}

The idea of the proof is the one sketched in Step 3.
The incidence scheme is defined by $m$ equations in a polynomial ring, and it has the smallest dimension that $m$ equations allow.
A scheme of this kind has no embedded components.
It is reduced at the laws of \cref{app:PC2:lem5}, hence reduced everywhere.
The same comparison of dimensions, made over $\Z$, shows that no component of the scheme over $\Z$ lies over a single prime number.
Purity then follows from \cref{src:14.6:lem2}.

We use the following standard facts on a Noetherian ring; see \cite{Stacks}.
Firstly, by Krull's height theorem every minimal prime of an ideal generated by $m$ elements has height at most $m$.
Secondly, polynomial rings over a field or over $\Z$ are regular, that is, their localizations at prime ideals are regular local rings, and a regular local ring is Cohen--Macaulay.
Thirdly, if $m$ elements of the maximal ideal of a Cohen--Macaulay local ring generate an ideal of height $m$, then the quotient by this ideal is again Cohen--Macaulay.
Fourthly, a Cohen--Macaulay local ring has no embedded primes: each of its associated primes is a minimal prime.
We also recall that the zero divisors of a Noetherian ring are the elements of its associated primes, and that an associated prime of a ring remains associated in the localization at this prime.

\begin{proof}[Proof of \cref{app:PC2:prop3}]
Step 1 (the fibers are domains).
Let $k$ be an algebraically closed field and $X$ the incidence over $k$.
By \cref{app:PC2:lem5}(iii) and (iv) the set $X^{\mathrm{ch}}$ is a nonempty open subset of $X$ of dimension $d_0$.
Since $X$ is irreducible, $\dim X=d_0$.
The ideal $I_k$ has one minimal prime $\mathfrak p$, the ideal of $X$, and its height is $\nu-d_0=m$.

Let $\mathfrak q$ be a prime of $P_k$ that contains $I_k$.
In the regular local ring $(P_k)_{\mathfrak q}$ the ideal generated by $I_k$ is generated by the $m$ elements $F_{n,t}$, and its only minimal prime is the one generated by $\mathfrak p$, of height $m$.
So the localization of $R_k$ at $\mathfrak q$ is Cohen--Macaulay and has no embedded primes.
An associated prime of $R_k$ is associated in the localization of $R_k$ at this prime, so it is minimal.
Hence $\overline{\mathfrak p}=\mathfrak p/I_k$ is the only associated prime of $R_k$, every zero divisor of $R_k$ lies in $\overline{\mathfrak p}$, and the map from $R_k$ to its localization $(R_k)_{\overline{\mathfrak p}}$ is injective.

It remains to see that $(R_k)_{\overline{\mathfrak p}}$ is a field.
Choose a law $x\in X^{\mathrm{ch}}$.
It is a smooth point of the incidence scheme by \cref{app:PC2:lem5}(ii), so the local ring $O$ of $R_k$ at $x$ is a domain by \cref{app:PC2:lem2}(ii).
The prime $\overline{\mathfrak p}$ is contained in the maximal ideal of $x$, so $(R_k)_{\overline{\mathfrak p}}$ is a localization of $O$ and hence a domain.
It has only one prime ideal, because $\overline{\mathfrak p}$ is a minimal prime.
A domain with only one prime ideal is a field.
So $R_k$ is a subring of a field, and its dimension is $\dim X=d_0$.
This proves (i).

\medskip\noindent
Step 2 (the ring over $\Z$).
Let $F$ be a prime field, $\overline F$ an algebraic closure, and put $P_F=P\otimes F$, $I_F=IP_F$ and $R_F=R\otimes F=P_F/I_F$.
The ring $R_F$ is a subring of $R\otimes\overline F$, because a field extension is faithfully flat, and $R\otimes\overline F$ is integral over it.
By Step 1 the ring $R_F$ is therefore a domain of dimension $d_0$.
Consequently every prime of $P_F$ that contains $I_F$ has height at least $\nu-d_0=m$.

Let $\mathfrak Q$ be a minimal prime of $I$ in $P$.
Its height is at most $m$.
We claim that $\mathfrak Q$ contains no prime number.
Suppose that $p\in\mathfrak Q$.
Then $\mathfrak Q/pP$ is a prime of $P/pP=P_{\F_p}$ that contains $I_{\F_p}$, so its height is at least $m$.
A chain of $m+1$ primes of $P_{\F_p}$ that ends at $\mathfrak Q/pP$ lifts to a chain of $m+1$ primes of $P$ that ends at $\mathfrak Q$, and all its members contain $p$.
Adding the zero ideal, which is a prime of the domain $P$ and does not contain $p$, we obtain a chain of $m+2$ primes.
So $\mathfrak Q$ has height at least $m+1$, a contradiction.

Thus every minimal prime of $I$ meets $\Z$ in zero.
The primes of $P$ that meet $\Z$ in zero correspond to the primes of $P_\Q$, with the same heights, and the minimal primes of $I$ correspond in this way to the minimal primes of $I_\Q$.
The ring $R_\Q=P_\Q/I_\Q$ is a domain of dimension $d_0$, so $I_\Q$ is a prime ideal of height $m$.
Hence $I$ has one minimal prime $\mathfrak Q_0$, and its height is $m$.

Let $\mathfrak q$ be a prime of $P$ that contains $I$.
In the regular local ring $P_{\mathfrak q}$ the ideal generated by $I$ is generated by $m$ elements and has height $m$.
As in Step 1 it follows that $R$ has no embedded primes.
So $\mathfrak Q_0/I$ is the only associated prime of $R$, and every zero divisor of $R$ lies in it.
A prime number $p$ does not lie in $\mathfrak Q_0$.
Multiplication by $p$ is therefore injective on $R$, and the additive group of $R$ is torsion-free.
It follows that $R$ is a subring of $R_\Q$, which is a domain.
Finally $R/pR=R_{\F_p}$ is a domain, as we saw.
This proves (ii).

\medskip\noindent
Step 3 (the chart).
We use the notation of the proof of \cref{app:PC2:lem5}(i) and (iv), over $\Z$.
Let $J$ consist of the quadratic monomials other than $x_1^2,\dots,x_c^2$, numbered $M_1,\dots,M_h$, and let $\delta\in P$ be the determinant of the square matrix $(\beta^s_{M_r})_{s,r}$ of size $h$.
Over $P[1/\delta]$ let $\alpha_{r,a}$ be the elements with
\[
\beta^s_{x_a^2}=\sum_{r=1}^{h}\alpha_{r,a}\,\beta^s_{M_r}\qquad(1\le s\le h,\ 1\le a\le c),
\]
and put $Q_a=x_a^2-\sum_r\alpha_{r,a}M_r$, as in \eqref{eq:PC2:relations}.
By Cramer's rule $\delta\alpha_{r,a}\in P$.
Let $\Gamma\in P[1/\delta]$ be the determinant of the square matrix of size $ce$ whose rows are the coefficients of the cubic forms $x_iQ_a$ on the $ce$ monomials $x_jx_d^2$, with $1\le i,j\le e$ and $1\le a,d\le c$, in a fixed order.
Each row has entries in $\delta^{-1}P$, so $\delta^{ce}\Gamma\in P$.
We let $\Delta$ be the image in $R$ of
\[
\delta^{ce+1}\,\Gamma\in P .
\]
For $c=0$ this is the determinant of the quadratic product.

Let $R\to A$ be a homomorphism that maps $\Delta$ to a unit.
Then $\delta$ becomes a unit, so that $P[1/\delta]$ maps to $A$, and $\Gamma$ becomes a unit.
Since $\delta$ is a unit, the quadratic product $\beta$ of the law over $A$ restricts to an isomorphism from the span of $M_1,\dots,M_h$ onto $W_A$.
So $\beta$ is onto, and its kernel is free with basis $Q_1,\dots,Q_c$.
Over a residue field of $A$ the forms $x_iQ_a$ have a nonzero minor of size $ce$, namely the image of $\Gamma$, so they are linearly independent.
This is the condition of independent consequences of \cref{src:15.1:def2}.

Consider the law over $\Z$ of \cref{app:PC2:lem5}(iv): $\beta(M_s)=w_s$, $\beta(x_a^2)=0$, $\mu=0$, $\tau=0$.
It defines a homomorphism $R\to\Z$.
Under it the matrix $(\beta^s_{M_r})$ becomes the identity matrix, so $\delta$ maps to $1$, all $\alpha_{r,a}$ map to $0$, and $Q_a$ maps to $x_a^2$.
The matrix that defines $\Gamma$ becomes a permutation matrix.
So $\Delta$ maps to $1$ or $-1$.
Composing with $\Z\to\F_p$ we see that the image of $\Delta$ in $R/pR$ is not zero.
This proves (iii).

\medskip\noindent
Step 4 (purity).
The ring $R$ is a domain and $\Delta\ne0$, so $R\to R[1/\Delta]$ is injective.
Both rings are torsion-free.
For a prime number $p$ the map $R/pR\to R[1/\Delta]/pR[1/\Delta]$ is the localization of the domain $R/pR$ at the nonzero image of $\Delta$, so it is injective.
By \cref{src:14.6:lem2} the inclusion $R\subseteq R[1/\Delta]$ is additively pure.
This proves (iv).

\medskip\noindent
Step 5 (descent of the rate).
The ring $R[1/\Delta]$ is not zero.
By (iii) the universal law over it has onto quadratic product and independent consequences, so by the hypothesis of (v) each of its multiplication tensors has asymptotic rank $n$ over $R[1/\Delta]$.
By (iv) and \cref{src:2.5} the corresponding multiplication tensor of the universal law has the same asymptotic rank over $R$.
Let now $C$ be a structural law of type $(1,e,h,g)$ over a nonzero commutative ring $A$.
By \cref{app:PC2:lem1} its multiplication tensors have asymptotic rank at most $n$ over $A$, and by \eqref{eq:src:4.1} they have asymptotic rank at least $n$.
No element of $A$ has been inverted.
This proves (v).

\medskip\noindent
Step 6 (smoothability).
Let $k$ be an algebraically closed field.
In the basis formed by $1$, the $x_i$, the $w_s$ and the $\ell_t$, the structure constants of a law in $X$ are its coordinates $\beta^s_{ij}$, $\mu^t_{si}$, $\tau^t_{ij}$ and zeros.
So $X$ maps by a morphism to the variety of all laws of rank $n$ of \cref{sec:src:4.1}.
By \cref{src:4.1:def1} the smoothable laws form a closed subset there, and their inverse image in $X$ is closed.
Under the hypothesis of (vi) it contains $X^{\mathrm{ch}}$, which is dense in the irreducible variety $X$.
So every law in $X$ is smoothable.
A field law of type $(1,e,h,g)$ over a field $F$ becomes, after a choice of bases and extension of scalars, a point of the incidence over an algebraic closure of $F$.
It is therefore geometrically smoothable.
This proves (vi).
\end{proof}

\begin{remark}\label{app:PC2:rem1}
Two points of this proof deserve to be kept apart.
The density of the laws with onto quadratic product and independent consequences among the points of the incidence over each field would not suffice for (iv).
Purity modulo $p$ needs that $R/pR$ has no nilpotent elements and no embedded components, and this is what the argument with the $m$ equations provides.
Secondly, the element $\Delta$ is inverted only in the universal ring.
A given structural law over a ring $A$ may well map $\Delta$ to zero, for instance when its quadratic product is zero; assertion (v) still applies to it.
\end{remark}

\subsubsection{Lower bounds for $B(H)$ and the case of equality}\label{sec:app:PC2:bounds}

The strict estimate compares $B(H)$, increased by a codimension, with the number $\theta_q$.
The bound $B(H)\ge p(q)$ of \cref{src:15.3:lem1}(ii) is attained when $H$ is spanned by vectors with a single nonzero entry that fill the outputs one after the other.
In this part we show that $B(H)$ is larger when $H$ is in a more general position with respect to the outputs, and we compute the codimension of the loci of the Grassmannian in which $H$ is in a special position.
The field $k$ is algebraically closed and the number $g$ of outputs is arbitrary.

We fix the terms.
For a nonzero linear form $\lambda$ on $k^g$ and every degree $d$ we write
\[
\pi_\lambda=\id\otimes\lambda\colon S_d\otimes k^g\to S_d ,
\]
and we call $\pi_\lambda$ a projection.
It commutes with multiplication by forms: $\pi_\lambda(Q\eta)=Q\,\pi_\lambda(\eta)$.
Its kernel on $S_1\otimes k^g$ is $S_1\otimes\ker\lambda$, a space of vectors of linear forms with $g-1$ outputs.
For a subspace $H\subseteq S_1\otimes k^g$ the rank of $\pi_\lambda$ on $H$ is the dimension of $\pi_\lambda(H)$.
When a basis $\lambda_1,\dots,\lambda_g$ of the linear forms on $k^g$ is given, we write $\pi_j$ for $\pi_{\lambda_j}$.
We say that $H$ lies on a line if $H\subseteq S_1\otimes\varepsilon$ for some nonzero vector $\varepsilon\in k^g$.
Then $H=A\otimes\varepsilon$ for a subspace $A\subseteq S_1$, and in particular $\dim H\le e$.
For $\dim H=e$ these are the subspaces $S_1\otimes\varepsilon$ of \cref{sec:src:15.3}.

Since the increments \eqref{eq:PC2:increments} of $\varphi$ decrease, we have
\begin{equation}\label{eq:PC2:concave}
\varphi(a)+\varphi(a')\ge\varphi(1)+\varphi(a+a'-1)=D_e+\varphi(a+a'-1)\qquad(a,a'\ge1,\ a+a'-1\le e).
\end{equation}
Indeed, $\varphi(a)-\varphi(1)$ is the sum of the $a-1$ increments from $1$ to $a$, and $\varphi(a+a'-1)-\varphi(a')$ is the sum of the $a-1$ increments from $a'$ to $a+a'-1$, each of which is at most the corresponding one in the first sum because $a'\ge1$.

\begin{lemma}\label{app:PC2:lem8}
Let $H\subseteq S_1\otimes k^g$ be a subspace of dimension $q\ge1$.
\begin{enumerate}[label=(\roman*)]
\item If $H$ lies on a line, then $B(H)=\varphi(q)$.
\item Let $\lambda$ be a nonzero linear form on $k^g$ and let $a$ be the rank of $\pi_\lambda$ on $H$.
Then
\[
B(H)\ge\varphi(a)+B(H\cap\ker\pi_\lambda)\ge\varphi(a)+p(q-a).
\]
\item If $q\le e$ and $H$ does not lie on a line, then
\[
B(H)\ge\varphi(q-1)+D_e .
\]
\end{enumerate}
\end{lemma}

The proof of (iii) has two cases.
If some projection has a rank on $H$ strictly between $0$ and $q$, the bound follows from (ii).
Otherwise $H$ is the graph of linear maps over one of its projections, and the relations $x_i\eta_1-x_1\eta_i$ between the elements of the graph produce enough elements of $S_2H$ whose first output is zero.

\begin{proof}
(i) If $H=A\otimes\varepsilon$, then $S_2H=(S_2A)\otimes\varepsilon$, of dimension $\varphi(q)$.

(ii) We have $\pi_\lambda(S_2H)=S_2\,\pi_\lambda(H)$, of dimension $\varphi(a)$.
The kernel of $\pi_\lambda$ on $S_2H$ contains $S_2(H\cap\ker\pi_\lambda)$.
This gives the first inequality.
The subspace $H\cap\ker\pi_\lambda$ has dimension $q-a$ and lies in $S_1\otimes\ker\lambda$.
The second inequality is \cref{src:15.3:lem1}(ii) for this subspace, with $g-1$ outputs; it is trivial when $q=a$.

(iii) For $q=1$ the space $H$ is spanned by one nonzero vector $\eta$, and $Q\mapsto Q\eta$ is injective on $S_2$, so $B(H)=D_e=\varphi(0)+D_e$.
Let $q\ge2$.

Suppose first that for some nonzero $\lambda$ the rank $a$ of $\pi_\lambda$ on $H$ satisfies $0<a<q$.
Then $q-a\le e-1$, so $p(q-a)=\varphi(q-a)$, and by (ii) and \eqref{eq:PC2:concave}
\[
B(H)\ge\varphi(a)+\varphi(q-a)\ge D_e+\varphi(q-1).
\]

Suppose now that every projection has rank $0$ or $q$ on $H$.
Some projection is not zero on $H$, so it is injective on $H$.
Choose a basis $\lambda_1,\dots,\lambda_g$ of the linear forms on $k^g$ such that $\pi_1$ is injective on $H$, and let $\varepsilon_1,\dots,\varepsilon_g$ be the dual basis of $k^g$.
Put $A=\pi_1(H)$, a subspace of $S_1$ of dimension $q$.
For $2\le j\le g$ let $T_j\colon A\to S_1$ be the linear map with $\pi_j(\eta)=T_j(\pi_1(\eta))$ for $\eta\in H$, so that $H$ consists of the vectors $(u,T_2u,\dots,T_gu)$ with $u\in A$.
If each $T_j$ were multiplication by a scalar $\gamma_j$, then $H$ would be $A\otimes(\varepsilon_1+\sum_j\gamma_j\varepsilon_j)$, a subspace on a line.
So some $T=T_j$ is not multiplication by a scalar.
We claim that there is $u_1\in A$ with $T(u_1)\notin ku_1$.
Otherwise $T(u)=\gamma(u)u$ with a scalar $\gamma(u)$ for every nonzero $u\in A$.
For linearly independent $u,u'$ the equation $T(u+u')=T(u)+T(u')$ gives $\gamma(u+u')(u+u')=\gamma(u)u+\gamma(u')u'$, hence $\gamma(u)=\gamma(u')$.
Proportional vectors have the same scalar as well, so $\gamma$ is constant and $T$ is multiplication by a scalar, a contradiction.

Choose the coordinates $x_1,\dots,x_e$ of $S_1$ such that $x_1=u_1$ and $x_1,\dots,x_q$ is a basis of $A$.
Let $\eta_i\in H$ be the element with $\pi_1(\eta_i)=x_i$, for $1\le i\le q$, and put
\[
\zeta_i=x_i\eta_1-x_1\eta_i\in S_1H\qquad(2\le i\le q).
\]
Then $\pi_1(\zeta_i)=x_ix_1-x_1x_i=0$ and $\pi_j(\zeta_i)=x_iT(x_1)-x_1T(x_i)$.
Let $N'$ be the kernel of $\pi_1$ on $S_2H$.
Since $\pi_1(S_2H)=S_2A$ has dimension $\varphi(q)$, we have $B(H)=\varphi(q)+\dim N'$.
The space $N'$ contains the products $x_l\zeta_i$ with $1\le l\le e$ and $2\le i\le q$.

Let $\overline S=S/(x_1)$, the polynomial ring in the classes $\overline x_2,\dots,\overline x_e$, and let $\rho\colon N'\to\overline S_3$ be $\pi_j$ followed by reduction modulo $x_1$.
Let $\overline T\in\overline S_1$ be the class of $T(x_1)$.
It is not zero, because $T(x_1)\notin kx_1$.
We have $\rho(x_l\zeta_i)=\overline x_l\,\overline x_i\,\overline T$.
The products $\overline x_l\overline x_i$ with $2\le l\le e$ and $2\le i\le q$ are the quadratic monomials in $\overline x_2,\dots,\overline x_e$ that are divisible by one of $\overline x_2,\dots,\overline x_q$.
Their number is $\binom e2-\binom{e-q+1}{2}$.
Multiplication by $\overline T$ is injective on $\overline S$, so
\[
\dim\rho(N')\ge\binom e2-\binom{e-q+1}{2}.
\]
The kernel of $\rho$ contains the $q-1$ elements $x_1\zeta_i$.
They are linearly independent: the classes modulo $x_1$ of the forms $\pi_j(\zeta_i)$ are $\overline x_i\overline T$ with $2\le i\le q$, which are independent, so the $\zeta_i$ are independent, and multiplication by $x_1$ is injective on $S\otimes k^g$.
Hence $\dim N'\ge\binom e2-\binom{e-q+1}{2}+q-1$ and
\[
B(H)\ge\varphi(q)+\binom e2-\binom{e-q+1}{2}+q-1 .
\]
By \eqref{eq:PC2:increments} we have $\varphi(q)=\varphi(q-1)+\binom{e-q+2}{2}$, and $\binom{e-q+2}{2}-\binom{e-q+1}{2}=e-q+1$.
The right side is therefore
\[
\varphi(q-1)+(e-q+1)+\binom e2+q-1=\varphi(q-1)+e+\binom e2=\varphi(q-1)+D_e .\qedhere
\]
\end{proof}

The next lemma gives the codimensions of the special loci.
Its parts (iii) and (iv) concern the rank of one projection, and part (v) concerns two projections at once.

\begin{lemma}\label{app:PC2:lem9}
Let $1\le q\le b$.
\begin{enumerate}[label=(\roman*)]
\item For every integer $B_0$ the subspaces $H$ with $B(H)\le B_0$ form a closed subset of $\operatorname{Gr}(q,b)$.
If $B(H_0)>B_0$ for some $H_0\in\operatorname{Gr}(q,b)$, this subset has codimension at least one.
\item If $q\le e$, the subspaces that lie on a line form a closed subset of $\operatorname{Gr}(q,b)$ of dimension $q(e-q)+g-1$, that is, of codimension $(g-1)(qe-1)$.
\item Let $\lambda$ be a nonzero linear form on $k^g$ and let $a$ be an integer with $0\le a\le\min(q,e)$ and $q-a\le(g-1)e$.
The subspaces $H$ on which $\pi_\lambda$ has rank $a$ form a locally closed irreducible subset $\Sigma_a(\lambda)$ of $\operatorname{Gr}(q,b)$ of codimension $(q-a)(e-a)$.
The map
\[
\Sigma_a(\lambda)\to\operatorname{Gr}(a,S_1)\times\operatorname{Gr}(q-a,S_1\otimes\ker\lambda),\qquad H\longmapsto\bigl(\pi_\lambda(H),\,H\cap\ker\pi_\lambda\bigr),
\]
is onto, and all its fibers are affine spaces of dimension $a((g-1)e-q+a)$.
For the other values of $a$ no subspace of dimension $q$ has rank $a$.
\item Let $0\le a\le\min(q,e)$.
For a fixed nonzero $\lambda$, the subspaces on which $\pi_\lambda$ has rank at most $a$ form a closed subset of codimension at least $(q-a)(e-a)$.
The subspaces on which some projection has rank at most $a$ form a closed subset of codimension at least $(q-a)(e-a)-(g-1)$.
\item Let $g\ge2$ and $q\le e$, and let $\lambda_1,\lambda_2$ be linearly independent linear forms on $k^g$.
The subspaces $H$ on which neither $\pi_{\lambda_1}$ nor $\pi_{\lambda_2}$ is injective form a closed subset of codimension at least $e-q+2$.
\end{enumerate}
\end{lemma}

\begin{proof}
(i) The set is closed by the argument in the proof of \cref{app:PC2:lem6}.
If it does not contain $H_0$, it is a proper closed subset of the irreducible variety $\operatorname{Gr}(q,b)$, so its dimension is smaller.

(ii) A nonzero subspace $A\otimes\varepsilon$ determines the line $k\varepsilon$ and the subspace $A$.
So the set in question is the image of the injective morphism from $\PP^{g-1}\times\operatorname{Gr}(q,S_1)$ to $\operatorname{Gr}(q,b)$ that sends $(k\varepsilon,A)$ to $A\otimes\varepsilon$.
The source is projective, so the image is closed, and its dimension is $g-1+q(e-q)$.
The codimension is
\[
q(ge-q)-q(e-q)-(g-1)=(g-1)(qe-1).
\]

(iii) Put $N_\lambda=\ker\pi_\lambda=S_1\otimes\ker\lambda$, a space of dimension $(g-1)e$.
The rank of $\pi_\lambda$ on $H$ is $a$ if and only if $\dim(H\cap N_\lambda)=q-a$.
This requires $a\le e$ and $q-a\le(g-1)e$, and it is a locally closed condition.
Let $G_\lambda$ be the group of the invertible linear maps of $S_1\otimes k^g$ that map $N_\lambda$ to itself.
It is a nonempty open subset of the linear space of all linear maps with this property, hence an irreducible variety.
Two subspaces $H,H'$ of dimension $q$ with $\dim(H\cap N_\lambda)=\dim(H'\cap N_\lambda)$ are conjugate under $G_\lambda$: one extends a basis of $H\cap N_\lambda$ to a basis of $N_\lambda$ and, separately, to a basis of $H$, completes the union to a basis of $S_1\otimes k^g$, does the same for $H'$, and maps the first basis to the second.
So $\Sigma_a(\lambda)$ is an orbit of $G_\lambda$, and it is irreducible.

Consider the map of the statement.
Let $A'\subseteq S_1$ have dimension $a$ and let $H'\subseteq N_\lambda$ have dimension $q-a$.
A subspace $H$ in the fiber over $(A',H')$ contains $H'$, and $H/H'$ is a subspace of $\pi_\lambda^{-1}(A')/H'$ that $\pi_\lambda$ maps isomorphically onto $A'$.
The map $\pi_\lambda^{-1}(A')/H'\to A'$ is onto with kernel $N_\lambda/H'$, of dimension $(g-1)e-q+a$.
The subspaces that it maps isomorphically onto $A'$ are the images of its linear sections, and these sections form an affine space with group of translations $\Hom(A',N_\lambda/H')$.
So the fiber is an affine space of dimension $a((g-1)e-q+a)$, and it is not empty.
The dimension of $\Sigma_a(\lambda)$ is therefore
\[
a(e-a)+(q-a)\bigl((g-1)e-q+a\bigr)+a\bigl((g-1)e-q+a\bigr)=a(e-a)+q\bigl((g-1)e-q+a\bigr),
\]
and its codimension is
\[
q(ge-q)-a(e-a)-q\bigl((g-1)e-q+a\bigr)=qe-qa-ae+a^2=(q-a)(e-a).
\]

(iv) For fixed $\lambda$ the set is closed, and it is the union of the sets $\Sigma_{a'}(\lambda)$ with $a'\le a$.
By (iii) each of them that is not empty has codimension $(q-a')(e-a')\ge(q-a)(e-a)$.
For the second assertion consider, in the product of $\operatorname{Gr}(q,b)$ and of the projective space $\PP^{g-1}$ of the linear forms up to scalars, the closed set of the pairs $(H,\lambda)$ such that $\pi_\lambda$ has rank at most $a$ on $H$.
Its fibers over the points of $\PP^{g-1}$ have codimension at least $(q-a)(e-a)$ in the Grassmannian, so its dimension is at most $g-1+q(b-q)-(q-a)(e-a)$.
Its image in $\operatorname{Gr}(q,b)$ is closed, because $\PP^{g-1}$ is projective, and has at most this dimension.

(v) The set is closed.
On each of its members $\pi_{\lambda_1}$ has rank at most $q-1$.
For $q\ge2$ the members on which this rank is at most $q-2$ form a set of codimension at least $2(e-q+2)$, by (iv); for $q=1$ there are none.
The others lie in $\Sigma_{q-1}(\lambda_1)$, which is irreducible of codimension $e-q+1$ by (iii).
The subspaces in $\Sigma_{q-1}(\lambda_1)$ on which $\pi_{\lambda_2}$ is not injective form a closed subset of $\Sigma_{q-1}(\lambda_1)$.
It is a proper subset.
To see this, choose vectors $\varepsilon_1,\varepsilon_2\in k^g$ with $\lambda_i(\varepsilon_j)=\delta_{ij}$, a subspace $A'\subseteq S_1$ of dimension $q$ and a linear map $T\colon A'\to S_1$ of rank $q-1$.
The subspace of the vectors $T(u)\otimes\varepsilon_1+u\otimes\varepsilon_2$ with $u\in A'$ lies in $\Sigma_{q-1}(\lambda_1)$, and $\pi_{\lambda_2}$ is injective on it.
A proper closed subset of $\Sigma_{q-1}(\lambda_1)$ has codimension at least $e-q+2$ in the Grassmannian.
\end{proof}

When a projection is injective on $H$, the subspace $H$ is the graph of linear maps over its image, as in the proof of \cref{app:PC2:lem8}(iii).
The next lemma organizes such subspaces in charts and bounds $B(H)$ from below in terms of the linear maps.
For a subspace $A\subseteq S_1$ and a linear map $T\colon A\to S_1$ let $Q(T)\subseteq S_2$ be the span of the quadratic forms
\[
u'\,T(u)-u\,T(u')\qquad(u,u'\in A),
\]
and put
\[
b(T)=\dim\bigl(S_1Q(T)\bigr).
\]

\begin{lemma}\label{app:PC2:lem10}
Let $g\ge2$ and $1\le q\le e$.
For a nonzero linear form $\lambda$ on $k^g$ let $O_\lambda$ be the open subset of $\operatorname{Gr}(q,b)$ formed by the subspaces on which $\pi_\lambda$ is injective.
\begin{enumerate}[label=(\roman*)]
\item Complete $\lambda$ by linear forms $\lambda'_2,\dots,\lambda'_g$ to a basis of the linear forms on $k^g$.
For $H\in O_\lambda$ put $A=\pi_\lambda(H)$ and let $T_j\colon A\to S_1$ be the linear map with $\pi_{\lambda'_j}(\eta)=T_j(\pi_\lambda(\eta))$ for $\eta\in H$.
The map $H\mapsto(A,T_2,\dots,T_g)$ identifies $O_\lambda$ with the vector bundle over $\operatorname{Gr}(q,S_1)$ whose fiber at $A$ is $\Hom(A,S_1)^{g-1}$.
\item There is a finite set $\Lambda_0$ of nonzero linear forms such that every subspace $H\in\operatorname{Gr}(q,b)$ on which some projection is injective lies in $O_\lambda$ for some $\lambda\in\Lambda_0$.
\item For $H\in O_\lambda$ with maps $T_2,\dots,T_g$ as in (i),
\[
B(H)\ge\varphi(q)+b(T_j)\qquad(2\le j\le g).
\]
\item Let $b_0$ and $u\ge0$ be integers such that, for every subspace $A\subseteq S_1$ of dimension $q$, the maps $T\in\Hom(A,S_1)$ with $b(T)\le b_0$ lie in a closed subset of $\Hom(A,S_1)$ of codimension at least $u$.
Then the subspaces $H\in O_\lambda$ with $B(H)\le\varphi(q)+b_0$ form a closed subset of $O_\lambda$ of codimension at least $(g-1)u$.
\end{enumerate}
\end{lemma}

\begin{proof}
(i) A subspace $H\in O_\lambda$ is the set of the vectors with $\lambda$-component $u$ and $\lambda'_j$-components $T_j(u)$, for $u\in A$, in the basis of $k^g$ dual to $\lambda,\lambda'_2,\dots,\lambda'_g$.
Conversely every $A$ and every choice of the $T_j$ define such a subspace.

(ii) Fix a basis $\lambda_1,\dots,\lambda_g$ of the linear forms and a subset $G\subseteq k$ with $q+1$ elements.
Let $\Lambda_0$ be the set of the nonzero forms $\sum_j\gamma_j\lambda_j$ with all $\gamma_j\in G$.
Let $H$ have a basis $\eta_1,\dots,\eta_q$ and let $P_j$ be the matrix with $e$ rows and $q$ columns of $\pi_j$ on $H$ in this basis.
The projection $\pi_\lambda$ with $\lambda=\sum_j\gamma_j\lambda_j$ has the matrix $\sum_j\gamma_jP_j$, and it is injective on $H$ if and only if some minor of size $q$ of this matrix is not zero.
The minors are homogeneous polynomials of degree $q$ in $\gamma_1,\dots,\gamma_g$.
If some projection is injective on $H$, one of these polynomials is not zero.
A nonzero polynomial of degree at most $q$ in each variable does not vanish at all points of $G^g$; this follows by induction on the number of variables, since a nonzero polynomial in one variable of degree at most $q$ has at most $q$ roots.
A point of $G^g$ at which the minor is not zero is not the origin, because the minor is homogeneous of positive degree.
It gives a form $\lambda\in\Lambda_0$ with $H\in O_\lambda$.

(iii) For $u\in A$ let $\eta_u\in H$ be the element with $\pi_\lambda(\eta_u)=u$, so that $\pi_{\lambda'_j}(\eta_u)=T_j(u)$.
For $u,u'\in A$ and $x\in S_1$ the element $\zeta=x(u'\eta_u-u\eta_{u'})$ of $S_2H$ satisfies
\[
\pi_\lambda(\zeta)=x(u'u-uu')=0,\qquad\pi_{\lambda'_j}(\zeta)=x\bigl(u'T_j(u)-uT_j(u')\bigr).
\]
So the kernel $N'$ of $\pi_\lambda$ on $S_2H$ has an image under $\pi_{\lambda'_j}$ that contains $S_1Q(T_j)$, and $\dim N'\ge b(T_j)$.
As $\pi_\lambda(S_2H)=S_2A$ has dimension $\varphi(q)$, we get $B(H)=\varphi(q)+\dim N'\ge\varphi(q)+b(T_j)$.

(iv) The set is closed in $O_\lambda$ by \cref{app:PC2:lem9}(i).
By (iii) each of its members has $b(T_j)\le b_0$ for all $j$.
In the description (i), its fiber over a point $A$ of $\operatorname{Gr}(q,S_1)$ is thus contained in a product of $g-1$ closed subsets of $\Hom(A,S_1)$ of codimension at least $u$.
So every fiber has codimension at least $(g-1)u$ in the fiber of the vector bundle, and the set has codimension at least $(g-1)u$ in $O_\lambda$.
\end{proof}

We can now treat the case in which the hypothesis of \cref{src:15.3:lem1}(iii) holds with equality.
The bounds (i) and (ii) of that lemma then fail to give a strict inequality for $q=e$, and only there.
The strict estimate is recovered in two ways, according to the position of $H$.

\begin{proposition}\label{app:PC2:equality}
Suppose that
\[
c+(g-1)e=\frac{C_e}{e},\qquad g\ge2,\qquad e\ge3,\qquad h\ge ge .
\]
Then the strict estimate holds for the triple $(e,c,g)$.
Consequently all strata of laws with deficient pairing have dimension strictly smaller than $d_0$, and the compatible law incidence over every algebraically closed field is irreducible of dimension $d_0$.
In detail, let $H\subseteq S_1\otimes k^g$ be a subspace of dimension $q$ with $1\le q\le b$.
\begin{enumerate}[label=(\roman*)]
\item If $q\ne e$, then $B(H)>q(c+b-q)$.
\item If $q=e$, then $q(c+b-q)=C_e$.
The subspaces of dimension $e$ that lie on a line are the subspaces $S_1\otimes\varepsilon$.
They form a closed subset of $\operatorname{Gr}(e,b)$ of codimension $(g-1)(e^2-1)>0$, and $B(H)=C_e$ for each of them.
\item If $q=e$ and $H$ does not lie on a line, then $B(H)\ge C_e+D_e-1>C_e$.
\end{enumerate}
\end{proposition}

\begin{proof}
Put $\gamma=c+(g-1)e=C_e/e$, so that $c+b-q=\gamma+e-q$ and $\theta_q=q(\gamma+e-q)$.
Write $q=ve+t$ with $0\le t<e$.
We use the identity
\[
\varphi(t)-\frac{t\,C_e}{e}=\frac{t(e-t)(2e-t+3)}{6}\qquad(0\le t\le e)
\]
from the proof of \cref{src:15.3:lem1}(iii).

Let $v=0$, so that $q=t$ with $1\le t\le e-1$.
Since $e\ge3$ we have $2e-t+3\ge e+4>6$, and the identity gives $\varphi(t)>tC_e/e+t(e-t)$.
Hence
\[
\theta_q=t\gamma+t(e-t)=\frac{t\,C_e}{e}+t(e-t)<\varphi(t)\le B(H).
\]
Let $v\ge1$ and $q\ne e$, so that $(v-1)e+t\ge1$.
Then $c+b-q=\gamma-(v-1)e-t<\gamma$.
If this number is not positive, then $\theta_q\le0<C_e\le B(H)$.
Otherwise
\[
\theta_q<q\gamma=\frac{q\,C_e}{e}=vC_e+\frac{t\,C_e}{e}\le vC_e+\varphi(t)\le B(H).
\]
This proves (i).
For $q\ne e$ the set $Z=\operatorname{Gr}(q,b)$ thus satisfies the strict estimate.

Let $q=e$.
Then $\theta_e=e\gamma=C_e$.
Assertion (ii) is \cref{app:PC2:lem8}(i) and \cref{app:PC2:lem9}(ii) with $q=e$; the codimension is positive because $g\ge2$.
The set $Z_1$ of the subspaces on a line satisfies the strict estimate, since $C_e+\codim Z_1>C_e$.
For a subspace $H$ that does not lie on a line, \cref{app:PC2:lem8}(iii) gives
\[
B(H)\ge\varphi(e-1)+D_e=C_e-1+D_e>C_e ,
\]
because $D_e\ge2$.
This is (iii), and the complement $Z_2$ of $Z_1$ satisfies the strict estimate with codimension zero.
So the strict estimate holds for every $q$.
Since $h\ge ge$, \cref{app:PC2:prop1,app:PC2:lem6} give the remaining assertions.
\end{proof}

The three conditions of \cref{app:PC2:equality} are used as follows.
For $g=1$ every subspace lies on a line and the locus in (ii) is the whole Grassmannian, so nothing is gained at $q=e$.
For $e=2$ the first step of the proof fails at $q=1$, where $\varphi(1)$ is equal to $C_e/e+(e-1)$.
The condition $h\ge ge$ ensures that some pairing has full rank.
It is in fact a consequence of the other conditions.
The number $C_e/e=(e+1)(e+2)/6$ is an integer only if $e$ is not divisible by three, so $e\ge4$, and then
\[
h-ge=D_e-\frac{C_e}{e}-e=\frac{e^2-1}{3}-e\ge0 .
\]
In the ranges of \cref{src:15.3} the equality $c+(g-1)e=C_e/e$ occurs with $e\ge3$ for the two triples $(4,1,2)$ and $(5,2,2)$ only.
It also occurs for $(1,0,2)$ and $(2,0,2)$, which belong to the classes (v) and (iv) of \cref{app:PC2:exceptions}.

\subsubsection{The strict estimate by exact comparison}\label{sec:app:PC2:tables}

We prove the strict estimate for the nine triples of class (iii) of \cref{app:PC2:exceptions}.
For most dimensions $q$ the bounds of \cref{sec:app:PC2:bounds} suffice, and the proof is a comparison of integers.
All these comparisons are displayed in \cref{tab:PC2:e4,tab:PC2:e5,tab:PC2:e6,tab:PC2:e7,tab:PC2:e8}.
In a few dimensions the comparison fails, and further arguments are needed.
Those for the triples $(5,0,3)$, $(6,0,3)$ and $(7,1,3)$ are given in this part.
The triples $(6,1,3)$ and $(6,2,3)$ are completed in \cref{sec:app:PC2:three}.

For a triple $(e,c,g)$ and $1\le q\le b$ put
\[
\omega'_q=\varphi(q)+(g-1)(qe-1)\quad(q\le e),\qquad
\omega_q=\begin{cases}\varphi(q-1)+D_e,&q\le e,\\ p(q),&q>e.\end{cases}
\]
These numbers do not depend on $c$.
By \cref{app:PC2:lem8,app:PC2:lem9}, the number $\omega'_q$ is the sum of $B(H)$ and of the codimension for the locus of the subspaces that lie on a line, and $\omega_q$ is a lower bound for $B(H)$ on all other subspaces of dimension $q$.

\begin{lemma}\label{app:PC2:lem11}
Let $1\le q\le b$.
Suppose that $\omega_q>\theta_q$ and, if $q\le e$, that also $\omega'_q>\theta_q$.
Then the strict estimate holds for $q$.
\end{lemma}

\begin{proof}
Let $q\le e$.
The subspaces on a line form a closed subset $Z_1$ of $\operatorname{Gr}(q,b)$ of codimension $(g-1)(qe-1)$, by \cref{app:PC2:lem9}(ii), and $B(H)=\varphi(q)$ on it, by \cref{app:PC2:lem8}(i).
So $B(H)+\codim Z_1=\omega'_q>\theta_q$ on $Z_1$.
On the complement $Z_2$ of $Z_1$ we have $B(H)\ge\varphi(q-1)+D_e=\omega_q>\theta_q$ by \cref{app:PC2:lem8}(iii).
Both sets satisfy the strict estimate.
For $q>e$ the whole Grassmannian satisfies it, since $B(H)\ge p(q)=\omega_q>\theta_q$ by \cref{src:15.3:lem1}(ii).
\end{proof}

The tables are computed from these definitions and from the following values of $\varphi(0),\dots,\varphi(e)$:
\begin{align*}
e=4&:\quad 0,\ 10,\ 16,\ 19,\ 20;\\
e=5&:\quad 0,\ 15,\ 25,\ 31,\ 34,\ 35;\\
e=6&:\quad 0,\ 21,\ 36,\ 46,\ 52,\ 55,\ 56;\\
e=7&:\quad 0,\ 28,\ 49,\ 64,\ 74,\ 80,\ 83,\ 84;\\
e=8&:\quad 0,\ 36,\ 64,\ 85,\ 100,\ 110,\ 116,\ 119,\ 120.
\end{align*}
For instance, for $(5,0,3)$ and $q=5$ we have $\omega_5=\varphi(4)+D_5=34+15=49$ and $\theta_5=5\cdot10=50$, and for $q=6$ we have $\omega_6=p(6)=C_5+\varphi(1)=50$ and $\theta_6=6\cdot9=54$.

\begin{table}[ht]
\centering
\caption{The triple $(4,2,2)$, with $b=8$, $D_e=10$, $C_e=20$. For $q\le e$ the column $\omega'_q$ contains $\varphi(q)+(g-1)(qe-1)$ and the column $\omega_q$ contains $\varphi(q-1)+D_e$; for $q>e$ the column $\omega_q$ contains $p(q)$. The last column contains $\theta_q=q(c+b-q)$.}\label{tab:PC2:e4}
\begin{tabular}{@{}rrrr@{\hspace{2.5em}}rrrr@{}}
\toprule
$q$ & $\omega'_q$ & $\omega_q$ & $\theta_q$ & $q$ & $\omega'_q$ & $\omega_q$ & $\theta_q$\\
\midrule
$1$ & $13$ & $10$ & $9$ & $5$ & -- & $30$ & $25$\\
$2$ & $23$ & $20$ & $16$ & $6$ & -- & $36$ & $24$\\
$3$ & $30$ & $26$ & $21$ & $7$ & -- & $39$ & $21$\\
$4$ & $35$ & $29$ & $24$ & $8$ & -- & $40$ & $16$\\
\bottomrule
\end{tabular}
\end{table}

\begin{table}[ht]
\centering
\caption{The triple $(5,0,3)$, with $b=15$, $D_e=15$, $C_e=35$. The columns are as in \cref{tab:PC2:e4}. An asterisk marks the entries $\omega_q$ that do not exceed $\theta_q$.}\label{tab:PC2:e5}
\begin{tabular}{@{}rrrr@{\hspace{2.5em}}rrrr@{}}
\toprule
$q$ & $\omega'_q$ & $\omega_q$ & $\theta_q$ & $q$ & $\omega'_q$ & $\omega_q$ & $\theta_q$\\
\midrule
$1$ & $23$ & $15$ & $14$ & $9$ & -- & $69$ & $54$\\
$2$ & $43$ & $30$ & $26$ & $10$ & -- & $70$ & $50$\\
$3$ & $59$ & $40$ & $36$ & $11$ & -- & $85$ & $44$\\
$4$ & $72$ & $46$ & $44$ & $12$ & -- & $95$ & $36$\\
$5$ & $83$ & $49^{*}$ & $50$ & $13$ & -- & $101$ & $26$\\
$6$ & -- & $50^{*}$ & $54$ & $14$ & -- & $104$ & $14$\\
$7$ & -- & $60$ & $56$ & $15$ & -- & $105$ & $0$\\
$8$ & -- & $66$ & $56$ &  &  &  & \\
\bottomrule
\end{tabular}
\end{table}

\begin{lemma}\label{app:PC2:lem12}
Let $(e,c,g)$ be one of the nine triples of class (iii) of \cref{app:PC2:exceptions}.
\begin{enumerate}[label=(\roman*)]
\item For every $q\le e$ we have $\omega'_q>\theta_q$.
\item We have $\omega_q>\theta_q$ for every $q$ with $1\le q\le b$, except in the following ten cases, in which $\omega_q\le\theta_q$:
\begin{align*}
(5,0,3)&:\quad q=5\ \ (49\le50),\qquad q=6\ \ (50\le54);\\
(6,0,3)&:\quad q=7\ \ (77\le77);\\
(6,1,3)&:\quad q=6\ \ (76\le78),\qquad q=7\ \ (77\le84);\\
(6,2,3)&:\quad q=5\ \ (73\le75),\qquad q=6\ \ (76\le84),\\
&\mathrel{\phantom{:}}\quad q=7\ \ (77\le91),\qquad q=8\ \ (92\le96);\\
(7,1,3)&:\quad q=8\ \ (112\le112).
\end{align*}
\end{enumerate}
Consequently the strict estimate holds for the triples $(4,2,2)$, $(7,0,3)$, $(8,0,3)$ and $(8,1,3)$, and for the other five triples it holds for every $q$ that is not in the list.
\end{lemma}

\begin{proof}
The two assertions are read off from the tables: \cref{tab:PC2:e4} for $(4,2,2)$, \cref{tab:PC2:e5} for $(5,0,3)$, \cref{tab:PC2:e6} for $e=6$, \cref{tab:PC2:e7} for $e=7$ and \cref{tab:PC2:e8} for $e=8$.
The last assertion follows from \cref{app:PC2:lem11}.
\end{proof}

\begin{table}[ht]
\centering
\caption{The triples $(6,c,3)$ with $c=0,1,2$, for which $b=18$, $D_e=21$, $C_e=56$. The columns are as in \cref{tab:PC2:e4}, with one column $\theta_q$ for each $c$. An asterisk marks the entries $\omega_q$ that do not exceed $\theta_q$ for at least one of the three values of $c$.}\label{tab:PC2:e6}
\begin{tabular}{@{}rrrrrr@{\hspace{2.5em}}rrrrrr@{}}
\toprule
$q$ & $\omega'_q$ & $\omega_q$ & $\theta_q$ & $\theta_q$ & $\theta_q$ & $q$ & $\omega'_q$ & $\omega_q$ & $\theta_q$ & $\theta_q$ & $\theta_q$\\
 & & & $c=0$ & $c=1$ & $c=2$ &  & & & $c=0$ & $c=1$ & $c=2$\\
\midrule
$1$ & $31$ & $21$ & $17$ & $18$ & $19$ & $10$ & -- & $108$ & $80$ & $90$ & $100$\\
$2$ & $58$ & $42$ & $32$ & $34$ & $36$ & $11$ & -- & $111$ & $77$ & $88$ & $99$\\
$3$ & $80$ & $57$ & $45$ & $48$ & $51$ & $12$ & -- & $112$ & $72$ & $84$ & $96$\\
$4$ & $98$ & $67$ & $56$ & $60$ & $64$ & $13$ & -- & $133$ & $65$ & $78$ & $91$\\
$5$ & $113$ & $73^{*}$ & $65$ & $70$ & $75$ & $14$ & -- & $148$ & $56$ & $70$ & $84$\\
$6$ & $126$ & $76^{*}$ & $72$ & $78$ & $84$ & $15$ & -- & $158$ & $45$ & $60$ & $75$\\
$7$ & -- & $77^{*}$ & $77$ & $84$ & $91$ & $16$ & -- & $164$ & $32$ & $48$ & $64$\\
$8$ & -- & $92^{*}$ & $80$ & $88$ & $96$ & $17$ & -- & $167$ & $17$ & $34$ & $51$\\
$9$ & -- & $102$ & $81$ & $90$ & $99$ & $18$ & -- & $168$ & $0$ & $18$ & $36$\\
\bottomrule
\end{tabular}
\end{table}

\begin{table}[ht]
\centering
\caption{The triples $(7,c,3)$ with $c=0,1$, for which $b=21$, $D_e=28$, $C_e=84$. The columns and the asterisk are as in \cref{tab:PC2:e6}.}\label{tab:PC2:e7}
\begin{tabular}{@{}rrrrr@{\hspace{2.5em}}rrrrr@{}}
\toprule
$q$ & $\omega'_q$ & $\omega_q$ & $\theta_q$ & $\theta_q$ & $q$ & $\omega'_q$ & $\omega_q$ & $\theta_q$ & $\theta_q$\\
 & & & $c=0$ & $c=1$ &  & & & $c=0$ & $c=1$\\
\midrule
$1$ & $40$ & $28$ & $20$ & $21$ & $12$ & -- & $164$ & $108$ & $120$\\
$2$ & $75$ & $56$ & $38$ & $40$ & $13$ & -- & $167$ & $104$ & $117$\\
$3$ & $104$ & $77$ & $54$ & $57$ & $14$ & -- & $168$ & $98$ & $112$\\
$4$ & $128$ & $92$ & $68$ & $72$ & $15$ & -- & $196$ & $90$ & $105$\\
$5$ & $148$ & $102$ & $80$ & $85$ & $16$ & -- & $217$ & $80$ & $96$\\
$6$ & $165$ & $108$ & $90$ & $96$ & $17$ & -- & $232$ & $68$ & $85$\\
$7$ & $180$ & $111$ & $98$ & $105$ & $18$ & -- & $242$ & $54$ & $72$\\
$8$ & -- & $112^{*}$ & $104$ & $112$ & $19$ & -- & $248$ & $38$ & $57$\\
$9$ & -- & $133$ & $108$ & $117$ & $20$ & -- & $251$ & $20$ & $40$\\
$10$ & -- & $148$ & $110$ & $120$ & $21$ & -- & $252$ & $0$ & $21$\\
$11$ & -- & $158$ & $110$ & $121$ &  &  &  &  & \\
\bottomrule
\end{tabular}
\end{table}

\begin{table}[ht]
\centering
\caption{The triples $(8,c,3)$ with $c=0,1$, for which $b=24$, $D_e=36$, $C_e=120$. The columns are as in \cref{tab:PC2:e6}.}\label{tab:PC2:e8}
\begin{tabular}{@{}rrrrr@{\hspace{2.5em}}rrrrr@{}}
\toprule
$q$ & $\omega'_q$ & $\omega_q$ & $\theta_q$ & $\theta_q$ & $q$ & $\omega'_q$ & $\omega_q$ & $\theta_q$ & $\theta_q$\\
 & & & $c=0$ & $c=1$ &  & & & $c=0$ & $c=1$\\
\midrule
$1$ & $50$ & $36$ & $23$ & $24$ & $13$ & -- & $230$ & $143$ & $156$\\
$2$ & $94$ & $72$ & $44$ & $46$ & $14$ & -- & $236$ & $140$ & $154$\\
$3$ & $131$ & $100$ & $63$ & $66$ & $15$ & -- & $239$ & $135$ & $150$\\
$4$ & $162$ & $121$ & $80$ & $84$ & $16$ & -- & $240$ & $128$ & $144$\\
$5$ & $188$ & $136$ & $95$ & $100$ & $17$ & -- & $276$ & $119$ & $136$\\
$6$ & $210$ & $146$ & $108$ & $114$ & $18$ & -- & $304$ & $108$ & $126$\\
$7$ & $229$ & $152$ & $119$ & $126$ & $19$ & -- & $325$ & $95$ & $114$\\
$8$ & $246$ & $155$ & $128$ & $136$ & $20$ & -- & $340$ & $80$ & $100$\\
$9$ & -- & $156$ & $135$ & $144$ & $21$ & -- & $350$ & $63$ & $84$\\
$10$ & -- & $184$ & $140$ & $150$ & $22$ & -- & $356$ & $44$ & $66$\\
$11$ & -- & $205$ & $143$ & $154$ & $23$ & -- & $359$ & $23$ & $46$\\
$12$ & -- & $220$ & $144$ & $156$ & $24$ & -- & $360$ & $0$ & $24$\\
\bottomrule
\end{tabular}
\end{table}

In two of the ten cases the general bound $\omega_q$ is equal to $\theta_q$.
There it is enough to know that $B(H)$ is larger than $\omega_q$ for some $H$.

\begin{lemma}\label{app:PC2:lem13}
The strict estimate holds for $q=7$ in the triple $(6,0,3)$ and for $q=8$ in the triple $(7,1,3)$.
\end{lemma}

\begin{proof}
In both cases $q>e$ and $\omega_q=\theta_q$, so $B(H)\ge\theta_q$ for every $H\in\operatorname{Gr}(q,b)$.
The open set of the $H$ with $B(H)\ge\theta_q+1$ satisfies the strict estimate.
Its complement $Z$ is the closed set of the $H$ with $B(H)\le\theta_q$.
We exhibit a subspace $H_0$ outside $Z$; then $\codim Z\ge1$ by \cref{app:PC2:lem9}(i), and $B(H)+\codim Z\ge\theta_q+1$ on $Z$.

Let $\varepsilon_1,\varepsilon_2,\varepsilon_3$ be the standard basis of $k^3$.
For $(6,0,3)$ let $H_0$ be spanned by the seven vectors $x_1\varepsilon_1,\dots,x_4\varepsilon_1$ and $x_1\varepsilon_2,x_2\varepsilon_2,x_3\varepsilon_2$.
Then $S_2H_0$ is the direct sum of $S_2\langle x_1,\dots,x_4\rangle\varepsilon_1$ and $S_2\langle x_1,x_2,x_3\rangle\varepsilon_2$, so
\[
B(H_0)=\varphi(4)+\varphi(3)=52+46=98>77=\theta_7 .
\]
For $(7,1,3)$ let $H_0$ be spanned by the eight vectors $x_i\varepsilon_1$ and $x_i\varepsilon_2$ with $1\le i\le4$.
Then
\[
B(H_0)=2\varphi(4)=148>112=\theta_8 .\qedhere
\]
\end{proof}

For the triple $(5,0,3)$ two dimensions remain, $q=5$ and $q=6$.
In the second, and again for $e=6$ in \cref{sec:app:PC2:three}, we need a projection whose rank on $H$ is neither very small nor maximal.
It is provided by the next lemma.

\begin{lemma}\label{app:PC2:lem14}
Let $g=3$ and let $H\subseteq S_1\otimes k^3$ be a subspace of dimension $e+1$ on which no projection is zero.
Then some projection has rank at most $e-1$ on $H$.
\end{lemma}

\begin{proof}
The map $\lambda\mapsto\pi_\lambda|_H$ from the space of the linear forms on $k^3$ to $\Hom(H,S_1)$ is linear, and it is injective by hypothesis.
Its image is a subspace $\Pi$ of dimension three.
In $\Hom(H,S_1)$, a space of matrices with $e$ rows and $e+1$ columns, the maps of rank at most $e-1$ form a closed cone of codimension $(e-(e-1))((e+1)-(e-1))=2$; this is the classical dimension of a determinantal variety \cite{BV88}.
We pass to the projective space of $\Hom(H,S_1)$, of dimension $e(e+1)-1$.
The cone defines a closed subvariety of dimension $e(e+1)-3$ and $\Pi$ defines a plane.
Two closed subvarieties of a projective space whose dimensions add up to at least the dimension of the space have a common point.
So $\Pi$ contains a nonzero map of rank at most $e-1$.
\end{proof}

For $q=5$ in the triple $(5,0,3)$ the bound $\omega_5=49$ is one less than $\theta_5=50$.
We show that the subspaces $H$ with $B(H)\le50$ form a set of codimension at least two.
On a subspace $H$ with an injective projection this comes from the two linear maps of which $H$ is the graph: each of them must satisfy a closed condition that a general map does not satisfy.

\begin{proposition}\label{app:PC2:prop4}
The strict estimate holds for the triple $(5,0,3)$.
\end{proposition}

\begin{proof}
Here $e=5$, $g=3$, $b=15$, $D_e=15$ and $C_e=35$.
By \cref{app:PC2:lem12} only $q=5$ and $q=6$ remain.

Let $q=5$, so that $\theta_5=50$.
By \cref{app:PC2:lem12}(i) the set $Z_1$ of the subspaces on a line satisfies the strict estimate.
Among the subspaces that do not lie on a line, those with $B(H)\ge51$ form a set $Z_2$ that satisfies the strict estimate with codimension zero.
Let $Z_3$ consist of the subspaces that do not lie on a line and have $B(H)\le50$.
On $Z_3$ we have $B(H)\ge\omega_5=49$.
It suffices to show that the closed set $E$ of all $H\in\operatorname{Gr}(5,15)$ with $B(H)\le50$ has codimension at least two, for then $B(H)+\codim Z_3\ge51$ on $Z_3$.

Let $\Lambda_0$ be the finite set of \cref{app:PC2:lem10}(ii).
A subspace $H\in E$ on which some projection is injective lies in $E\cap O_\lambda$ for some $\lambda\in\Lambda_0$.
Since $q=e$, the image of $H$ under $\pi_\lambda$ is $S_1$, and $H$ is the graph of two linear maps $T_2,T_3\colon S_1\to S_1$.
We apply \cref{app:PC2:lem10}(iv) with $b_0=15$, for which $\varphi(5)+b_0=50$, and with $u=1$.
Its hypothesis is that the maps $T\colon S_1\to S_1$ with $b(T)\le15$ lie in a proper closed subset of $\Hom(S_1,S_1)$.
The condition $b(T)\le15$ is closed, because $b(T)$ is the rank of a matrix whose entries are linear functions of $T$.
It does not hold for all $T$.
Let $T$ be the map with $T(x_i)=\gamma_ix_i$, where $\gamma_1,\dots,\gamma_5$ are distinct elements of $k$.
Then $x_jT(x_i)-x_iT(x_j)=(\gamma_i-\gamma_j)x_ix_j$, so $Q(T)$ is spanned by the monomials $x_ix_j$ with $i\ne j$, and $S_1Q(T)$ is spanned by the cubic monomials other than the five cubes $x_i^3$.
Hence $b(T)=35-5=30>15$.
\Cref{app:PC2:lem10}(iv) now shows that $E\cap O_\lambda$ has codimension at least two.

A subspace $H\in E$ on which no projection is injective belongs to the set of \cref{app:PC2:lem9}(v), formed with two coordinate projections.
This set has codimension at least $e-q+2=2$.
So $E$ is contained in a finite union of sets of codimension at least two.

Let $q=6$, so that $\theta_6=54$.
Let $Z_1$ be the set of the subspaces on which some projection has rank at most one.
By \cref{app:PC2:lem9}(iv) it is closed of codimension at least $(6-1)(5-1)-2=18$.
On it $B(H)\ge p(6)=50$, and $50+18>54$.
Let $H$ be in the complement of $Z_1$.
Every projection has rank at least two on $H$, and by \cref{app:PC2:lem14} some projection has rank $a\le4$ on $H$.
So $a$ is $2$, $3$ or $4$, and \cref{app:PC2:lem8}(ii) gives
\[
B(H)\ge\varphi(a)+p(6-a)=\varphi(a)+\varphi(6-a).
\]
The three values are $25+34=59$, $31+31=62$ and $34+25=59$.
All exceed $54$, so the complement of $Z_1$ satisfies the strict estimate.
\end{proof}

With \cref{app:PC2:lem12,app:PC2:lem13,app:PC2:prop4} the strict estimate is proved for the triples $(4,2,2)$, $(5,0,3)$, $(6,0,3)$, $(7,0,3)$, $(8,0,3)$ and $(8,1,3)$, and for the triple $(7,1,3)$ as well, where $q=8$ was the only exception.

\subsubsection{Three top directions with one or two quadratic relations}\label{sec:app:PC2:three}

Of the nine triples of class (iii), the triples $(6,1,3)$ and $(6,2,3)$ remain.
By \cref{app:PC2:lem12} the comparison of integers fails for $q=6,7$ when $c=1$ and for $q=5,6,7,8$ when $c=2$.
The deficits are larger than for $(5,0,3)$, and the argument of \cref{app:PC2:prop4} has to be refined in two respects.
Firstly, for a subspace $H$ that is the graph of two linear maps over an injective projection, we need to know that the maps $T$ with small $b(T)$ form a set of codimension three, four or five, and not only a proper closed set.
This is obtained from the eigenvalues of $T$.
Secondly, for the subspaces of dimension $q=e$ on which no projection is injective, we use that two square matrices which span a pencil of singular matrices satisfy many equations.

We begin with the linear maps.
Let $A$ be a vector space of dimension $m$ over $k$, and let $k[A]$ be its symmetric algebra, a polynomial ring in $m$ variables with parts $k[A]_d$.
For an endomorphism $M$ of $A$ let $Q(M)\subseteq k[A]_2$ be the span of the quadratic forms $u'M(u)-uM(u')$ with $u,u'\in A$, and put
\[
b_A(M)=\dim\bigl(A\,Q(M)\bigr),
\]
the dimension of the space of cubic forms spanned by the products of the elements of $Q(M)$ with the elements of $A$.
For $A=S_1$ this is the number $b(M)$ of \cref{app:PC2:lem10}.

\begin{lemma}\label{app:PC2:lem15}
Let $A$ be a vector space of dimension $m$ over $k$.
\begin{enumerate}[label=(\roman*)]
\item We have $b_A(PMP^{-1})=b_A(M)$ for every invertible $P$, and for every integer $b_0$ the endomorphisms $M$ with $b_A(M)\le b_0$ form a closed subset of $\End(A)$.
\item Let $d_1,\dots,d_r$ be the multiplicities of the eigenvalues of $M$ as roots of its characteristic polynomial.
Then
\[
b_A(M)\ge\binom{m+2}{3}-\sum_{i=1}^{r}\binom{d_i+2}{3},
\]
with equality when $M$ is diagonalizable.
\item If $m=5$, the endomorphisms with $b_A(M)\le20$ form a closed subset of codimension at least three.
If $m=6$, those with $b_A(M)\le28$ form a closed subset of codimension at least four, and those with $b_A(M)\le20$ a closed subset of codimension at least five.
\item Suppose that $A$ is a subspace of $S_1$, choose a complement of $A$ in $S_1$, and for $T\in\Hom(A,S_1)$ let $\overline T\in\End(A)$ be the composition of $T$ with the projection of $S_1$ onto $A$ along the complement.
Then $b(T)\ge b_A(\overline T)$.
Consequently, if the endomorphisms $M$ of $A$ with $b_A(M)\le b_0$ form a closed set of codimension at least $u$, then the maps $T\in\Hom(A,S_1)$ with $b(T)\le b_0$ lie in a closed subset of $\Hom(A,S_1)$ of codimension at least $u$.
\end{enumerate}
\end{lemma}

\begin{proof}
(i) An invertible map $P$ of $A$ extends to an automorphism of the algebra $k[A]$, and
\[
P\bigl(u'M(u)-uM(u')\bigr)=P(u')\,(PMP^{-1})(Pu)-P(u)\,(PMP^{-1})(Pu').
\]
So $Q(PMP^{-1})=P(Q(M))$ and $A\,Q(PMP^{-1})=P(A\,Q(M))$, which has the same dimension as $A\,Q(M)$.
In a basis $x_1,\dots,x_m$ of $A$ the space $A\,Q(M)$ is spanned by the cubic forms $x_l(x_jM(x_i)-x_iM(x_j))$, whose coefficients are linear functions of $M$.
The condition $b_A(M)\le b_0$ says that the matrix of these coefficients has rank at most $b_0$, a closed condition.

(ii) Suppose first that $M$ is diagonalizable, and let $x_1,\dots,x_m$ be a basis of eigenvectors, with $M(x_i)=\gamma_ix_i$.
Then $x_jM(x_i)-x_iM(x_j)=(\gamma_i-\gamma_j)x_ix_j$, so $Q(M)$ is spanned by the monomials $x_ix_j$ with $\gamma_i\ne\gamma_j$.
The space $A\,Q(M)$ is spanned by the cubic monomials whose three variables do not all belong to the same eigenspace.
The cubic monomials in the variables of an eigenspace of dimension $d$ number $\binom{d+2}{3}$.
This gives the equality.

In general choose a basis in which the matrix of $M$ is upper triangular, with the eigenvalues on the diagonal, each as often as its multiplicity.
For $t\ne0$ let $P_t$ be the diagonal matrix with entries $1,t,\dots,t^{m-1}$.
The matrix $M_t=P_t^{-1}MP_t$ has the entries $t^{j-i}M_{ij}$.
These are polynomials in $t$, and for $t=0$ we obtain the diagonal part $M_0$ of $M$.
By (i) we have $b_A(M_t)=b_A(M)$ for $t\ne0$, and the condition $b_A\le b_A(M)$ is closed, so $b_A(M_0)\le b_A(M)$.
The diagonal matrix $M_0$ has eigenspaces of dimensions $d_1,\dots,d_r$, and the first part of the proof applies to it.

(iii) Let $m$ be $5$ or $6$.
Suppose that all multiplicities $d_i$ of the eigenvalues of $M$ are at most $m-2$.
The function $d\mapsto\binom{d+2}{3}$ has the increments $\binom{d+2}{2}$, which grow with $d$.
So the sum $\sum_i\binom{d_i+2}{3}$ grows when one unit is moved from a multiplicity to another one that is at least as large.
Starting from any multiplicities with $\sum_id_i=m$ and $d_i\le m-2$, we move units from the other multiplicities to the largest one until it equals $m-2$, and then, if two multiplicities $1$ remain, one unit from one of them to the other.
The sum grows at each step, and we end at the two multiplicities $m-2$ and $2$.
So under these constraints the sum is at most $\binom m3+\binom43=\binom m3+4$.
By (ii),
\[
b_A(M)\ge\binom{m+2}{3}-\binom m3-4 ,
\]
which is $35-10-4=21$ for $m=5$ and $56-20-4=32$ for $m=6$.
Hence an endomorphism with $b_A(M)\le20$ for $m=5$, or with $b_A(M)\le28$ for $m=6$, has an eigenvalue of multiplicity at least $m-1$.

Let $\mathcal E$ be the set of the endomorphisms with an eigenvalue of multiplicity at least $m-1$.
Such an endomorphism has at most two eigenvalues, and it is conjugate to a matrix in Jordan form of one of finitely many shapes.
For a given shape and given eigenvalues the endomorphisms form one conjugacy class.
The dimension of a conjugacy class is $m^2$ minus the dimension of the centralizer of one of its elements.
The centralizer of a matrix in Jordan form has dimension at least $m$: it contains the matrices which, in each Jordan block, of size $s$ say, are a linear combination of the $s$ linearly independent powers of the nilpotent part of the block.
So each conjugacy class has dimension at most $m^2-m$, and $\mathcal E$ has dimension at most $m^2-m+2$.
Its codimension is at least $m-2$, which is three for $m=5$ and four for $m=6$.
The sets in the statement are closed by (i) and contained in $\mathcal E$.
This proves the first two assertions.

Let $m=6$ and $b_A(M)\le20$.
Then $M\in\mathcal E$.
The endomorphisms in $\mathcal E$ with only one eigenvalue form a set of dimension at most $m^2-m+1=31$, of codimension at least five.
Suppose that $M$ has two eigenvalues, $\gamma$ of multiplicity five and $\gamma'$ of multiplicity one.
Let $A_5$ be the generalized eigenspace of $\gamma$, of dimension five and stable under $M$, and let $y$ be an eigenvector for $\gamma'$, so that $A=A_5\oplus ky$.
For $u\in A_5$ we have $yM(u)-uM(y)=y\,(M-\gamma')(u)$.
The map $M-\gamma'$ is invertible on $A_5$, so $Q(M)$ contains $yA_5$, and $A\,Q(M)$ contains $y\,A\,A_5$.
The space $A\,A_5$ consists of the quadratic forms without term in $y^2$; it has dimension $21-1=20$.
So $y\,A\,A_5$ has dimension $20$, and all its elements are divisible by $y$.
Suppose that the restriction of $M$ to $A_5$ is not multiplication by a scalar.
As in the proof of \cref{app:PC2:lem8}(iii) there is $u\in A_5$ with $M(u)\notin ku$.
Let $u'\in A_5$ be not proportional to $u$.
The quadratic form $F=u'M(u)-uM(u')$ is not zero: otherwise the linear form $u$ would divide $u'M(u)$ in the polynomial ring $k[A]$, hence divide $u'$ or $M(u)$, which is not the case.
The cubic form $uF$ lies in $A\,Q(M)$ and in $k[A_5]$, so it is not divisible by $y$.
Hence $b_A(M)\ge21$, contrary to the assumption.
So $M$ is multiplication by $\gamma$ on $A_5$, that is, $M$ is diagonalizable with eigenvalues $\gamma$, five times, and $\gamma'$.
The centralizer of such an endomorphism has dimension $25+1$, its conjugacy class has dimension $10$, and with the two eigenvalues these endomorphisms form a set of dimension $12$.
Altogether the closed set of the $M$ with $b_A(M)\le20$ has dimension at most $31$ and codimension at least five.

(iv) Let $z_1,\dots,z_{e-m}$ be a basis of the complement.
Reduction modulo the ideal generated by the $z_i$ is a surjective homomorphism from $S$ onto $k[A]$ that restricts to the projection $S_1\to A$.
It maps $u'T(u)-uT(u')$ to $u'\overline T(u)-u\overline T(u')$, so it maps $Q(T)$ onto $Q(\overline T)$ and $S_1Q(T)$ onto $A\,Q(\overline T)$.
Hence $b(T)\ge b_A(\overline T)$.
The map $T\mapsto\overline T$ from $\Hom(A,S_1)$ to $\End(A)$ is linear and onto.
The maps $T$ with $b(T)\le b_0$ lie in the inverse image of the set of the $M$ with $b_A(M)\le b_0$, and the inverse image of a closed set of codimension at least $u$ under a surjective linear map is closed of codimension at least $u$.
\end{proof}

The second tool concerns pencils of square matrices.
A matrix $A_0$ of rank $e-1$ is singular, and we ask how many matrices $A$ have the property that all matrices $A_0+tA$ are singular.

\begin{lemma}\label{app:PC2:lem16}
Let $A_0$ be a square matrix of size $e$ and rank $e-1$ over $k$.
The square matrices $A$ of size $e$ for which the polynomial $\det(A_0+tA)$ in $t$ is zero form a closed subset of codimension at least $e$ in the space of all square matrices of size $e$.
\end{lemma}

\begin{proof}
The set is closed, since it is defined by the vanishing of the coefficients of the polynomial.
There are invertible matrices $P,P'$ such that $PA_0P'$ is the diagonal matrix with $e-1$ entries $1$ and one entry $0$.
Since $\det(P(A_0+tA)P')$ is a nonzero multiple of $\det(A_0+tA)$ and $A\mapsto PAP'$ is a linear automorphism of the space of matrices, we may assume that $A_0$ is this diagonal matrix.
Write $A$ in blocks,
\[
A=\begin{pmatrix}B&v\\u&d\end{pmatrix},
\]
with a square matrix $B$ of size $e-1$, a column $v$, a row $u$ and a scalar $d$.
Then
\[
A_0+tA=\begin{pmatrix}I+tB&tv\\tu&td\end{pmatrix}.
\]
Over the ring $k[[t]]$ of formal power series the matrix $I+tB$ is invertible, with inverse $\sum_{j\ge0}(-t)^jB^j$, and
\[
\det(A_0+tA)=\det(I+tB)\Bigl(td-t^2\sum_{j\ge0}(-t)^j\,uB^jv\Bigr).
\]
The first factor is a unit of $k[[t]]$.
So the determinant is zero if and only if $d=0$ and $uB^jv=0$ for every $j\ge0$.

Let $(B,v,u)$ satisfy these equations, and let $Y$ be the span of the vectors $v,Bv,B^2v,\dots$ in $k^{e-1}$.
Then $Y$ is stable under $B$, it contains $v$, and $u$ vanishes on $Y$.
Let $j=\dim Y$, with $0\le j\le e-1$.
The subspaces $Y$ of dimension $j$ depend on $j(e-1-j)$ parameters.
For a given $Y$, the matrices $B$ that map $Y$ to itself form a linear space of dimension $(e-1)^2-j(e-1-j)$, the vectors $v\in Y$ form a space of dimension $j$, and the rows $u$ that vanish on $Y$ form a space of dimension $e-1-j$.
So for each $j$ the triples $(B,v,u)$ in question lie in a set of dimension at most
\[
j(e-1-j)+(e-1)^2-j(e-1-j)+j+(e-1-j)=(e-1)^2+(e-1)=e^2-e .
\]
With $d=0$, the set of the lemma has dimension at most $e^2-e$, and codimension at least $e$.
\end{proof}

\begin{lemma}\label{app:PC2:lem17}
Let $g=3$ and $e\ge2$.
The subspaces $H\in\operatorname{Gr}(e,3e)$ on which every projection has rank $e-1$ lie in a constructible subset of codimension at least $2e+1$.
\end{lemma}

\begin{proof}
Fix a basis of $S_1$, let $\lambda_1,\lambda_2,\lambda_3$ be the coordinate forms on $k^3$, and let $\pi_j=\pi_{\lambda_j}$ be the coordinate projections.
A frame of a subspace $H$ of dimension $e$ is a basis $\eta_1,\dots,\eta_e$ of $H$.
To a frame we attach the three square matrices $P_1,P_2,P_3$ of size $e$, where the $i$th column of $P_j$ consists of the coordinates of $\pi_j(\eta_i)$.
The triples that arise are those for which the matrix with $3e$ rows obtained by stacking $P_1,P_2,P_3$ has rank $e$.
They form an open subset $\mathcal F$ of the space of triples of matrices, of dimension $3e^2$.
The map $\mathcal F\to\operatorname{Gr}(e,3e)$ that sends a frame to its span is a surjective morphism.
Its fibers are the orbits of the group of invertible matrices $\gamma$ of size $e$, which acts by $P_j\mapsto P_j\gamma$, and each fiber has dimension $e^2$.
In a frame of $H$ the projection $\pi_\lambda$ with $\lambda=\gamma_1\lambda_1+\gamma_2\lambda_2+\gamma_3\lambda_3$ has the matrix $\gamma_1P_1+\gamma_2P_2+\gamma_3P_3$.

Let $\mathcal L\subseteq\mathcal F$ be the set of the triples such that $P_1$ has rank $e-1$ and the polynomials $\det(P_1+tP_2)$ and $\det(P_1+tP_3)$ are zero.
The matrices $P_1$ of rank $e-1$ lie in the hypersurface $\det P_1=0$, of dimension $e^2-1$.
For each of them the matrices $P_2$, and likewise the matrices $P_3$, form a set of dimension at most $e^2-e$ by \cref{app:PC2:lem16}.
So $\dim\mathcal L\le3e^2-2e-1$.
The set $\mathcal L$ is mapped to itself by the group, because $\det((P_1+tP_j)\gamma)=\det(P_1+tP_j)\det\gamma$.
It is therefore a union of fibers, and its image in the Grassmannian is a constructible set of dimension at most
\[
3e^2-2e-1-e^2=2e^2-(2e+1)=\dim\operatorname{Gr}(e,3e)-(2e+1),
\]
by \cref{src:3.7}.

Let now $H$ be a subspace on which every projection has rank $e-1$, and take a frame of $H$.
Then $P_1$ has rank $e-1$.
For every $t\in k$ the matrix $P_1+tP_j$ is the matrix of a projection, so its determinant vanishes.
Since $k$ is infinite, the polynomials $\det(P_1+tP_j)$ are zero.
So the frame lies in $\mathcal L$, and $H$ lies in the image of $\mathcal L$.
\end{proof}

We come to the two triples.
Throughout the proof we use the three bounds of \cref{app:PC2:lem8}, the codimensions of \cref{app:PC2:lem9}, and the values $\varphi(0),\dots,\varphi(6)=0,21,36,46,52,55,56$.

\begin{proposition}\label{app:PC2:prop5}
The strict estimate holds for the triples $(6,1,3)$ and $(6,2,3)$.
\end{proposition}

\begin{proof}
Here $e=6$, $g=3$, $b=18$, $D_e=21$ and $C_e=56$.
The number $\theta_q=q(c+18-q)$ grows with $c$.
So a constructible subset $Z$ of $\operatorname{Gr}(q,18)$ with
\begin{equation}\label{eq:PC2:six}
B(H)+\codim Z>q(20-q)\qquad\text{for every }H\in Z
\end{equation}
satisfies the strict estimate both for $c=2$ and for $c=1$.
By \cref{app:PC2:lem12} it suffices to show, for $q=5,6,7,8$, that $\operatorname{Gr}(q,18)$ is a finite union of constructible subsets with the property \eqref{eq:PC2:six}.
The right side of \eqref{eq:PC2:six} is $75$, $84$, $91$, $96$ for $q=5,6,7,8$.
The open set of the subspaces $H$ for which $B(H)$ exceeds this number has the property, with codimension zero.
We therefore have to cover the subspaces for which $B(H)$ is at most this number.

\medskip\noindent
The dimension $q=5$.
The subspaces on a line have the property \eqref{eq:PC2:six}, because $\omega'_5=113>75$.
Let $H$ be a subspace that does not lie on a line, so that $B(H)\ge\omega_5=73$, and suppose $B(H)\le75$.
We distinguish four cases.

Firstly, suppose that some projection has rank at most one on $H$.
By \cref{app:PC2:lem9}(iv) such subspaces form a closed set of codimension at least $(5-1)(6-1)-2=18$, and $73+18>75$.

Secondly, suppose that some projection has rank $a=2$ or $a=3$ on $H$.
By \cref{app:PC2:lem8}(ii), $B(H)\ge\varphi(a)+\varphi(5-a)=36+46=82$.
This contradicts $B(H)\le75$, so the case does not occur.

Thirdly, suppose that some projection is injective on $H$.
Then $H\in O_\lambda$ for some $\lambda$ in the finite set $\Lambda_0$ of \cref{app:PC2:lem10}(ii).
In $O_\lambda$ the subspace $H$ is the graph of two linear maps $T_2,T_3\colon A\to S_1$ over a subspace $A\subseteq S_1$ of dimension five.
By \cref{app:PC2:lem15}(iii) and (iv), with $m=5$, the maps $T\in\Hom(A,S_1)$ with $b(T)\le20$ lie in a closed subset of codimension at least three.
Since $\varphi(5)+20=75$, \cref{app:PC2:lem10}(iv) shows that the subspaces in $O_\lambda$ with $B(H)\le75$ form a closed subset of codimension at least six, and $73+6>75$.

Fourthly, in the remaining case every projection has rank four on $H$.
In particular two coordinate projections are not injective on $H$.
By \cref{app:PC2:lem9}(v) such subspaces form a closed set of codimension at least $e-q+2=3$, and $73+3>75$.

\medskip\noindent
The dimension $q=6$.
The subspaces on a line have the property \eqref{eq:PC2:six}, because $\omega'_6=126>84$.
Let $H$ be a subspace that does not lie on a line, so that $B(H)\ge\omega_6=76$, and suppose $B(H)\le84$.

Firstly, suppose that some projection has rank at most one on $H$.
Such subspaces form a closed set of codimension at least $(6-1)(6-1)-2=23$, and $76+23>84$.

Secondly, suppose that some projection has rank $a=2$, $3$ or $4$ on $H$.
Then $B(H)\ge\varphi(a)+\varphi(6-a)$, which is $36+52=88$ for $a=2$ and $a=4$, and $46+46=92$ for $a=3$.
This contradicts $B(H)\le84$.

Thirdly, suppose that some projection is injective on $H$, so that $H\in O_\lambda$ for some $\lambda\in\Lambda_0$.
Since $q=e$, the subspace $H$ is the graph of two endomorphisms $T_2,T_3$ of $S_1$, and $b(T_j)=b_{S_1}(T_j)$.
By \cref{app:PC2:lem15}(iii), with $m=6$, the endomorphisms with $b\le28$ form a closed set of codimension at least four, and those with $b\le20$ a closed set of codimension at least five.
We have $\varphi(6)+28=84$ and $\varphi(6)+20=76$.
By \cref{app:PC2:lem10}(iv) the subspaces in $O_\lambda$ with $B(H)\le84$ form a closed set of codimension at least eight, and those with $B(H)\le76$ a closed set of codimension at least ten.
If $77\le B(H)\le84$, we use the first set: $77+8>84$.
If $B(H)=76$, we use the second: $76+10>84$.

Fourthly, in the remaining case every projection has rank five on $H$.
By \cref{app:PC2:lem17} such subspaces lie in a constructible set of codimension at least $2e+1=13$, and $76+13>84$.

\medskip\noindent
The dimension $q=7$.
Every subspace has $B(H)\ge p(7)=C_e+\varphi(1)=77$.
The subspaces on which some projection has rank at most one form a closed set of codimension at least $(7-1)(6-1)-2=28$, and $77+28>91$.
Let $H$ be a subspace on which every projection has rank at least two.
By \cref{app:PC2:lem14} some projection has rank $a\le5$ on $H$, so $2\le a\le5$, and \cref{app:PC2:lem8}(ii) gives
\[
B(H)\ge\varphi(a)+\varphi(7-a),
\]
which is $36+55=91$ for $a=2$ and $a=5$, and $46+52=98$ for $a=3$ and $a=4$.
So $B(H)\ge91$.
The subspaces with $B(H)\le91$ form a closed set, and it is a proper subset of the Grassmannian: the subspace $H_0$ used for $(6,0,3)$ in the proof of \cref{app:PC2:lem13} has $B(H_0)=98$.
By \cref{app:PC2:lem9}(i) this closed set has codimension at least one, and $91+1>91$.

\medskip\noindent
The dimension $q=8$.
Every subspace has $B(H)\ge p(8)=C_e+\varphi(2)=92$.
The subspaces on which some projection has rank at most two form a closed set of codimension at least $(8-2)(6-2)-2=22$, and $92+22>96$.
If some projection has rank $a=3$, $4$ or $5$ on $H$, then
\[
B(H)\ge\varphi(a)+p(8-a)=\varphi(a)+\varphi(8-a),
\]
which is $46+55=101$, $52+52=104$ and $55+46=101$; all exceed $96$.
In the remaining case every projection has rank six on $H$.
Consider a coordinate projection $\pi_1=\pi_{\lambda_1}$ and the subspace $H'=H\cap\ker\pi_1$ of dimension two of $S_1\otimes\ker\lambda_1$, a space with two outputs.
If $H'$ does not lie on a line, then by \cref{app:PC2:lem8}(ii) and (iii)
\[
B(H)\ge\varphi(6)+B(H')\ge56+\varphi(1)+D_e=98>96 .
\]
Suppose that $H'$ lies on a line.
By \cref{app:PC2:lem9}(ii), for two outputs and dimension two, the subspaces on a line form a closed subset of codimension $2\cdot6-1=11$ of $\operatorname{Gr}(2,S_1\otimes\ker\lambda_1)$.
By \cref{app:PC2:lem9}(iii) the map $H\mapsto(\pi_1(H),H\cap\ker\pi_1)$ from $\Sigma_6(\lambda_1)$ is onto with fibers of constant dimension.
So the subspaces $H\in\Sigma_6(\lambda_1)$ for which $H'$ lies on a line form a set of codimension $11$ in $\Sigma_6(\lambda_1)$, and of codimension at least $11$ in the Grassmannian.
Now $92+11>96$.

\medskip\noindent
In each of the four dimensions the Grassmannian is thus covered by finitely many constructible sets with the property \eqref{eq:PC2:six}.
\end{proof}

With \cref{app:PC2:lem12,app:PC2:lem13,app:PC2:prop5} the strict estimate is proved for all four triples of range (c) of \cref{src:15.3}.
For $(8,1,3)$ no dimension is exceptional, and for $(7,1,3)$ the only exceptional dimension is $q=8$.

\subsubsection{Small embedding dimension}\label{sec:app:PC2:small}

For the six triples of class (iv) of \cref{app:PC2:exceptions} we have $h<ge$.
The open subset of Step 2 of the outline is then empty, and we use \cref{app:PC2:prop2} in its place.
Its hypothesis \eqref{eq:PC2:quad-estimate} involves the number $S(K)=\dim(S_1K)$ for subspaces $K$ of $S_2$, and we need lower bounds for it.
As for $B(H)$, they come from leading monomials.

For a set $\mathcal M$ of quadratic monomials let $x\mathcal M$ be the set of the cubic monomials $x_iM$ with $1\le i\le e$ and $M\in\mathcal M$.
For $1\le l\le D_e$ let $\sigma_e(l)$ be the least number of elements of $x\mathcal M$, for $\mathcal M$ a set of $l$ quadratic monomials in $e$ variables.

\begin{lemma}\label{app:PC2:lem18}
\begin{enumerate}[label=(\roman*)]
\item Let $K$ be a subspace of $S_2$ and let $\mathcal M$ be the set of the leading monomials of the nonzero elements of $K$, for some monomial order.
Then $\mathcal M$ has $\dim K$ elements and $S(K)$ is at least the number of elements of $x\mathcal M$.
In particular $S(K)\ge\sigma_e(\dim K)$.
\item For $e=2,3,4$ the numbers $\sigma_e(l)$, for $l=1,\dots,D_e$, are
\begin{align*}
e=2&:\quad 2,\ 3,\ 4;\\
e=3&:\quad 3,\ 5,\ 6,\ 8,\ 9,\ 10;\\
e=4&:\quad 4,\ 7,\ 9,\ 10,\ 13,\ 15,\ 16,\ 18,\ 19,\ 20.
\end{align*}
\item For $e=4$ the sets $\mathcal M$ of four quadratic monomials for which $x\mathcal M$ has $\sigma_4(4)=10$ elements are the four sets $\{x_ix_1,x_ix_2,x_ix_3,x_ix_4\}$ with $1\le i\le4$.
\end{enumerate}
\end{lemma}

\begin{proof}
(i) Bringing a basis of $K$ into echelon form with respect to the monomial order, we obtain a basis $Q_1,\dots,Q_l$ of $K$ with distinct leading monomials $M_1,\dots,M_l$, and these are all the leading monomials of elements of $K$.
The leading monomial of $x_iQ_j$ is $x_iM_j$.
For each monomial in $x\mathcal M$ choose one product $x_iQ_j$ with this leading monomial.
Forms with distinct leading monomials are linearly independent, and the chosen products lie in $S_1K$.

(ii) and (iii) These are counts over finitely many sets.
For each $e\le4$ one lists the sets of quadratic monomials, of which there are at most $2^{10}$, and counts the elements of $x\mathcal M$ for each.
For $e=4$ and $l=4$ there are $210$ sets, and the count gives ten elements for the four sets of (iii) and more for the others.
\end{proof}

For a triple $(e,c,g)$ with $e\le4$ and $1\le k\le h$ put
\[
\xi_k=k(c+k)+g\,\sigma_e(c+k)-ge(c+k).
\]
By \cref{app:PC2:lem18}(i) the left side of \eqref{eq:PC2:quad-estimate}, minus its right side, is at least $\xi_k+\codim Y$ for every $K$.
\Cref{tab:PC2:xi} gives the numbers $\xi_k$ for the six triples.
For instance, for $(4,0,3)$ and $k=4$ we have $\xi_4=16+3\cdot10-48=-2$.

\begin{table}[ht]
\centering
\caption{The numbers $\xi_k=k(c+k)+g\,\sigma_e(c+k)-ge(c+k)$ for the six triples of class (iv), for $1\le k\le h$.}\label{tab:PC2:xi}
\begin{tabular}{@{}lrrrrrrrrrrr@{}}
\toprule
$(e,c,g)$ & $h$ & $\xi_1$ & $\xi_2$ & $\xi_3$ & $\xi_4$ & $\xi_5$ & $\xi_6$ & $\xi_7$ & $\xi_8$ & $\xi_9$ & $\xi_{10}$\\
\midrule
$(2,0,2)$ & $3$ & $1$ & $2$ & $5$ &&&&&&&\\
$(2,0,3)$ & $3$ & $1$ & $1$ & $3$ &&&&&&&\\
$(3,0,3)$ & $6$ & $1$ & $1$ & $0$ & $4$ & $7$ & $12$ &&&&\\
$(4,0,3)$ & $10$ & $1$ & $1$ & $0$ & $-2$ & $4$ & $9$ & $13$ & $22$ & $30$ & $40$\\
$(2,1,2)$ & $2$ & $0$ & $2$ &&&&&&&&\\
$(3,1,2)$ & $5$ & $0$ & $0$ & $4$ & $8$ & $14$ &&&&&\\
\bottomrule
\end{tabular}
\end{table}

When $\xi_k>0$, the whole Grassmannian $\operatorname{Gr}(c+k,S_2)$ satisfies \eqref{eq:PC2:quad-estimate}.
Six entries of the table are not positive.
For the five entries equal to zero it is enough that $S(K)$ exceeds $\sigma_e(c+k)$ for one subspace $K$.
For the entry $-2$ we determine all subspaces $K$ with the least value of $S(K)$: they are the multiples of one linear form.

\begin{proposition}\label{app:PC2:prop6}
Let $(e,c,g)$ be one of the six triples of class (iv) of \cref{app:PC2:exceptions}.
Then for every $k$ with $1\le k\le h$ the Grassmannian $\operatorname{Gr}(c+k,S_2)$ is a finite union of constructible subsets $Y$ that satisfy \eqref{eq:PC2:quad-estimate}.
\end{proposition}

\begin{proof}
By \cref{tab:PC2:xi} it remains to treat $k=3$ for $(3,0,3)$, $k=3$ and $k=4$ for $(4,0,3)$, $k=1$ for $(2,1,2)$, and $k=1$ and $k=2$ for $(3,1,2)$.
Put $l=c+k$.

Consider first the five cases with $\xi_k=0$.
In these cases $(e,l)$ is $(3,3)$, $(4,3)$, $(2,2)$, $(3,2)$ and $(3,3)$, so that $l\le e$.
Let $Y_1$ be the set of the subspaces $K$ with $S(K)\ge\sigma_e(l)+1$.
On $Y_1$ the left side of \eqref{eq:PC2:quad-estimate} exceeds the right side by at least $\xi_k+g>0$.
The complement $Y_2$ of $Y_1$ is closed, since $S(K)$ is the rank of a matrix whose entries are regular functions locally on the Grassmannian.
It is a proper subset.
Indeed, let $K_0$ be the span of $x_1^2,\dots,x_l^2$.
The space $S_1K_0$ is spanned by the $le$ distinct monomials $x_ix_a^2$, so $S(K_0)=le$, and $le$ is $9$, $12$, $4$, $6$, $9$ in the five cases, against $\sigma_e(l)=6$, $9$, $3$, $5$, $6$.
So $\codim Y_2\ge1$, and on $Y_2$ the left side of \eqref{eq:PC2:quad-estimate} exceeds the right side by at least $\xi_k+1>0$.

Let now $(e,c,g)=(4,0,3)$ and $k=4$, so that $l=4$, $\sigma_4(4)=10$ and $\xi_4=-2$.
The Grassmannian $\operatorname{Gr}(4,S_2)$ has dimension $4\cdot6=24$.
On the set $Y_1$ of the subspaces with $S(K)\ge11$, the left side of \eqref{eq:PC2:quad-estimate} is at least $16+33=49$ and the right side is $48$.
Let $Y_2$ be the set of the subspaces with $S(K)=10$.
We show that every $K\in Y_2$ is of the form $\ell S_1$ with a nonzero linear form $\ell$.
These subspaces are the image of the projective space of $S_1$, of dimension three, under the morphism $\ell\mapsto\ell S_1$.
So $\codim Y_2\ge21$, and on $Y_2$ the left side of \eqref{eq:PC2:quad-estimate} is at least $16+30+21$.

Let $K\in Y_2$.
Fix a monomial order and let $\mathcal M$ be the set of the leading monomials of $K$.
By \cref{app:PC2:lem18}(i) the set $x\mathcal M$ has at most $S(K)=10$ elements, hence $10$ elements, and by \cref{app:PC2:lem18}(iii) the set $\mathcal M$ consists of the four monomials divisible by one variable.
We call this variable $x_0$ and the other three variables $y_1,y_2,y_3$.
No nonzero element of $K$ is a form in $y_1,y_2,y_3$ alone, because its leading monomial is divisible by $x_0$.
So $K$ projects isomorphically onto the span of $x_0^2,x_0y_1,x_0y_2,x_0y_3$ along the span of the monomials in $y_1,y_2,y_3$, and $K$ has a basis of the form
\[
Q_0=x_0^2+R_0,\qquad Q_i=x_0y_i+R_i\quad(i=1,2,3),
\]
with quadratic forms $R_0,\dots,R_3$ in $y_1,y_2,y_3$.

We now use the lexicographic order in which $x_0$ is the largest variable.
The leading monomials of $Q_0$ and $Q_i$ are $x_0^2$ and $x_0y_i$.
The ten products $x_0Q_0$, $y_jQ_0$ and $y_jQ_i$ with $i\le j$ have the leading monomials $x_0^3$, $x_0^2y_j$ and $x_0y_iy_j$.
These are distinct, and they are all the cubic monomials divisible by $x_0$.
Since $S(K)=10$, the ten products form a basis of $S_1K$.
Every nonzero element of $S_1K$ has therefore a leading monomial divisible by $x_0$, and $S_1K$ contains no nonzero form in $y_1,y_2,y_3$ alone.

For $i\ne j$ the element $y_jQ_i-y_iQ_j=y_jR_i-y_iR_j$ of $S_1K$ is a form in $y_1,y_2,y_3$ alone, so it is zero.
Thus $y_jR_i=y_iR_j$.
Since $y_i$ and $y_j$ have no common factor, $y_i$ divides $R_i$, say $R_i=y_iL_i$ with a linear form $L_i$ in $y_1,y_2,y_3$.
Then $y_jy_iL_i=y_iy_jL_j$ gives $L_i=L_j$.
Let $L$ be this common linear form.
Next,
\[
(x_0-L)Q_i-y_iQ_0=(x_0-L)(x_0+L)y_i-y_ix_0^2-y_iR_0=-y_i\bigl(L^2+R_0\bigr)
\]
is an element of $S_1K$ and a form in $y_1,y_2,y_3$ alone, so $R_0=-L^2$.
Hence $Q_i=(x_0+L)y_i$ and $Q_0=(x_0+L)(x_0-L)$.
The forms $y_1,y_2,y_3,x_0-L$ are a basis of $S_1$, so $K=(x_0+L)S_1$.
No coefficient was divided, and the argument holds in every characteristic.
\end{proof}

\subsubsection{Proofs of the main results}\label{sec:app:PC2:proofs}

We assemble the proof of \cref{app:PC2:exceptions} and then deduce Steps 2 to 5 of the outline.
\Cref{tab:PC2:cases} shows which argument covers which triple.

\begin{proof}[Proof of \cref{app:PC2:exceptions}]
We go through the five classes.

Class (i).
For $g=2$ the inequality $c+e<C_e/e=(e+1)(e+2)/6$ is equivalent to $6c<e^2-3e+2=(e-1)(e-2)$.
For $c=0$ this means $e\ge3$, for $c=1$ it means $e\ge5$, and for $c=2$ it means $e\ge6$.
For $3\le c\le6$ and $e\ge2c$ it holds, since $(2c-1)(2c-2)-6c=4c^2-12c+2>0$ for $c\ge3$ and $(e-1)(e-2)$ grows with $e$.
For $g=3$ and $c=0$ the inequality $2e<(e+1)(e+2)/6$ is equivalent to $e^2-9e+2>0$, that is, to $e\ge9$.
In this class $e\ge2$, and
\[
h=D_e-c>D_e-\frac{C_e}{e}+(g-1)e=\frac{e^2-1}{3}+(g-1)e\ge(e-1)+(g-1)e=ge-1,
\]
so that $h\ge ge$.
By the proof of \cref{src:15.3:lem1}(iii) every subspace $H$ of dimension $q$ with $1\le q\le b$ has $B(H)>\theta_q$.
So the whole Grassmannian satisfies the strict estimate, for every $q$.
\Cref{app:PC2:prop1} gives the assertions.

Class (ii).
For $(4,1,2)$ we have $c+(g-1)e=5=C_4/4$ and $h=9\ge8$; for $(5,2,2)$ we have $c+(g-1)e=7=C_5/5$ and $h=13\ge10$.
\Cref{app:PC2:equality} applies.

Class (iii).
The numbers $c+(g-1)e$ and $C_e/e$ are $6$ and $5$ for $(4,2,2)$, they are $2e$ and $(e+1)(e+2)/6$ for the triples $(e,0,3)$ with $5\le e\le8$, that is, $10$ and $7$, $12$ and $28/3$, $14$ and $12$, $16$ and $15$, and they are $13$ and $28/3$, $14$ and $28/3$, $15$ and $12$, $17$ and $15$ for $(6,1,3)$, $(6,2,3)$, $(7,1,3)$, $(8,1,3)$.
The pairs $(h,ge)$ are $(8,8)$, $(15,15)$, $(21,18)$, $(28,21)$, $(36,24)$, $(20,18)$, $(19,18)$, $(27,21)$, $(35,24)$, in the order of the statement.
So $c+(g-1)e>C_e/e$ and $h\ge ge$ in all nine cases.
The strict estimate holds by \cref{app:PC2:lem12} for $(4,2,2)$, $(7,0,3)$, $(8,0,3)$ and $(8,1,3)$, by \cref{app:PC2:lem12,app:PC2:lem13} for $(6,0,3)$ and $(7,1,3)$, by \cref{app:PC2:prop4} for $(5,0,3)$, and by \cref{app:PC2:prop5} for $(6,1,3)$ and $(6,2,3)$.
\Cref{app:PC2:prop1} gives the assertions.

Class (iv).
The pairs $(h,ge)$ are $(3,4)$, $(3,6)$, $(6,9)$, $(10,12)$, $(2,4)$, $(5,6)$, in the order of the statement, so $h<ge$.
In all six triples $c\le1$.
By \cref{app:PC2:prop6} the hypothesis of \cref{app:PC2:prop2} holds, and \cref{app:PC2:prop2} gives the assertions.

Class (v).
For $e=1$ we have $D_e=C_e=1$ and $h=1$, so the number $m=g(eD_e-C_e)$ of equations is zero.
The incidence is the affine space of all triples $(\beta,\mu,\tau)$, of dimension $\nu=1+g+g=d_0$.

The five classes exhaust the three ranges.
In range (a) with $c=0$, the triples with $e=1$, $e=2$ and $e\ge3$ are in the classes (v), (iv) and (i).
With $c=1$, where $e\ge2$, the triples with $e=2,3$, with $e=4$ and with $e\ge5$ are in the classes (iv), (ii) and (i).
With $c=2$, where $e\ge4$, the triples with $e=4$, with $e=5$ and with $e\ge6$ are in the classes (iii), (ii) and (i).
With $3\le c\le6$ all triples are in class (i).
In range (b) the triples with $e=1$, with $2\le e\le4$, with $5\le e\le8$ and with $e\ge9$ are in the classes (v), (iv), (iii) and (i).
The four triples of range (c) are in class (iii).
\end{proof}

\begin{table}[ht]
\centering
\caption{The triples $(e,c,g)$ of the three ranges of \cref{src:15.3}, with the class of \cref{app:PC2:exceptions} to which they belong and the results that prove the irreducibility of the incidence.}\label{tab:PC2:cases}
\begin{tabular}{@{}llllp{0.47\textwidth}@{}}
\toprule
$g$ & $c$ & $e$ & class & irreducibility of the incidence\\
\midrule
$2$ & $0$ & $1$ & (v) & no equations\\
$2$ & $0$ & $2$ & (iv) & \cref{app:PC2:prop2,app:PC2:prop6}\\
$2$ & $0$ & $e\ge3$ & (i) & \cref{src:15.3:lem1}(iii), \cref{app:PC2:prop1}\\
$2$ & $1$ & $2$, $3$ & (iv) & \cref{app:PC2:prop2,app:PC2:prop6}\\
$2$ & $1$ & $4$ & (ii) & \cref{app:PC2:equality}\\
$2$ & $1$ & $e\ge5$ & (i) & \cref{src:15.3:lem1}(iii), \cref{app:PC2:prop1}\\
$2$ & $2$ & $4$ & (iii) & \cref{app:PC2:lem12,app:PC2:prop1}\\
$2$ & $2$ & $5$ & (ii) & \cref{app:PC2:equality}\\
$2$ & $2$ & $e\ge6$ & (i) & \cref{src:15.3:lem1}(iii), \cref{app:PC2:prop1}\\
$2$ & $3,\dots,6$ & $e\ge2c$ & (i) & \cref{src:15.3:lem1}(iii), \cref{app:PC2:prop1}\\
\midrule
$3$ & $0$ & $1$ & (v) & no equations\\
$3$ & $0$ & $2$, $3$, $4$ & (iv) & \cref{app:PC2:prop2,app:PC2:prop6}\\
$3$ & $0$ & $5$ & (iii) & \cref{app:PC2:lem12,app:PC2:prop4,app:PC2:prop1}\\
$3$ & $0$ & $6$ & (iii) & \cref{app:PC2:lem12,app:PC2:lem13,app:PC2:prop1}\\
$3$ & $0$ & $7$, $8$ & (iii) & \cref{app:PC2:lem12,app:PC2:prop1}\\
$3$ & $0$ & $e\ge9$ & (i) & \cref{src:15.3:lem1}(iii), \cref{app:PC2:prop1}\\
\midrule
$3$ & $1$, $2$ & $6$ & (iii) & \cref{app:PC2:lem12,app:PC2:prop5,app:PC2:prop1}\\
$3$ & $1$ & $7$ & (iii) & \cref{app:PC2:lem12,app:PC2:lem13,app:PC2:prop1}\\
$3$ & $1$ & $8$ & (iii) & \cref{app:PC2:lem12,app:PC2:prop1}\\
\bottomrule
\end{tabular}
\end{table}

The next corollary contains Steps 2 to 5 of the outline, and with them the first two assertions of \cref{src:15.3}.
It uses the theorem on the charts in the following form, which is proved in \cref{sec:app:PC1}.
For every triple $(e,c,g)$ of the three ranges, every structural law of type $(1,e,D_e-c,g)$ with onto quadratic product and independent consequences, over every nonzero commutative ring, has optimal multiplication rate, and over an algebraically closed field these laws are smoothable.

\begin{corollary}\label{app:PC2:cor1}
Let $(e,c,g)$ be a triple in one of the ranges (a), (b), (c) of \cref{src:15.3}, and let $R$ be the coordinate ring over $\Z$ of the incidence of the structural laws of type $(1,e,D_e-c,g)$, as in \cref{sec:app:PC2:scheme}.
\begin{enumerate}[label=(\roman*)]
\item Over every algebraically closed field the compatible law incidence is irreducible of dimension $d_0$, and its coordinate ring is a domain.
\item The ring $R$ is a torsion-free domain, and $R/pR$ is a domain for every prime number $p$.
\item The laws with onto quadratic product and independent consequences form an open subset of the incidence over every algebraically closed field, and this subset is not empty in any characteristic.
There is an element $\Delta\in R$, not zero modulo any prime number, such that the universal law over $R[1/\Delta]$ has onto quadratic product and independent consequences, and $R\to R[1/\Delta]$ is injective and additively pure.
\item Every structural law of type $(1,e,D_e-c,g)$ over every nonzero commutative ring has optimal multiplication rate, with no condition on its quadratic product or on its pairing.
\item Every field law of type $(1,e,D_e-c,g)$ is geometrically smoothable.
\end{enumerate}
\end{corollary}

\begin{proof}
In the three ranges $c\le e$: in range (a) we have $e\ge2c$, in range (b) $c=0$, and in range (c) $c\le2<e$.
Also $c<D_e$.
By \cref{app:PC2:exceptions} the incidence is irreducible of dimension $d_0$ over every algebraically closed field.
So \cref{app:PC2:prop3} applies.
Its parts (i) and (ii) give (i) and (ii).
The first assertion of (iii) is \cref{app:PC2:lem5}(i) and (iv), and the second is \cref{app:PC2:prop3}(iii) and (iv).
The hypotheses of \cref{app:PC2:prop3}(v) and (vi) are the two assertions of the theorem on the charts, so we obtain (iv) and (v).
\end{proof}

In terms of the outline in \cref{sec:src:15.3}, assertion (i) is Step 2 together with the first half of Step 3, assertion (ii) is the second half of Step 3, and assertions (iii) and (iv) are Step 4.
The exceptions of Step 5 are the classes (ii) to (v) of \cref{app:PC2:exceptions}.
In the classes (ii) and (iii) the hypothesis of \cref{src:15.3:lem1}(iii) fails and the strict estimate is proved by other means.
In the classes (iv) and (v) the open subset of Step 2 is empty, and the laws with onto quadratic product take its place.
Step 6 is \cref{app:PC2:prop7} below.

\begin{remark}\label{app:PC2:rem2}
The computations used in this subsection are exact computations with integers.
The entries of \cref{tab:PC2:e4,tab:PC2:e5,tab:PC2:e6,tab:PC2:e7,tab:PC2:e8,tab:PC2:xi} are values of explicit expressions in binomial coefficients, and \cref{app:PC2:lem18}(ii) and (iii) are counts over the sets of quadratic monomials in at most four variables.
For the four triples of range (c), the comparisons of \cref{app:PC2:lem12}, the numbers that occur in the proof of \cref{app:PC2:prop5} and the bounds $21$ and $32$ in the proof of \cref{app:PC2:lem15}(iii) are also recomputed by the program \texttt{continuation\_round47\_shadow\_audit.py} in the directory \texttt{29\_round45\_47\_point\_kernel\_sources} of the supplementary archive.
These computations establish the numerical comparisons and nothing more.
The lower bounds for $B(H)$ and $S(K)$, and the codimensions with which they are combined, are proved above over every algebraically closed field.
No computation over a finite field and no sampling enters the proofs of this subsection.
\end{remark}

\subsubsection{Algebras with local geometric fibers}\label{sec:app:PC2:fibers}

The last assertion of \cref{src:15.3} concerns a finite free algebra over an arbitrary ring that is not given with a decomposition into layers.
Its proof is Step 6 of the outline, and it follows the proof of \cref{src:14.9:thm2} with two nested saturated lattices in place of one.
Over a valuation ring the saturated lattices give a structural law.
Over the residue field its quadratic product can fail to be onto and its pairing can be deficient.
For this reason the statement for all structural laws, \cref{app:PC2:cor1}(iv), is needed here; the theorem on the charts alone would not suffice.

\begin{proposition}\label{app:PC2:prop7}
Let $A$ be a nonzero commutative ring and let $C$ be a finite free commutative associative unital $A$-algebra of rank $r$.
Suppose that every geometric prime fiber of $C$ is a local algebra whose radical Hilbert function is $(1,e,D_e-c,g)$ for a triple $(e,c,g)$ in one of the ranges (a), (b), (c) of \cref{src:15.3}.
The triple may vary with the prime.
Then $\tR_A(M_C^{(m)})=r$ for every fixed order $m\ge3$.
\end{proposition}

\begin{proof}
Steps 1 to 3 of the proof of \cref{src:14.9:thm2} use only that the geometric prime fibers of $C$ are local, and we repeat them briefly.
The extension $A\to C$ is faithfully flat, hence pure, and by \cref{src:2.4} it suffices to bound the rate of the $C$-algebra $C\otimes_AC$.
This algebra has an augmentation, given by multiplication.
By the local-to-global formula of \cref{src:14.1:cor2} it suffices to bound, for every bounded real seminorm of $C$ with associated valuation ring $O$ and fraction field $K$, the rate of the $O$-algebra $D=C\otimes_AO$.
It is free of rank $r$ and has a split augmentation $D\to O$.
The kernel $J$ of the augmentation is a direct summand of $D$, hence free of rank $r-1$ over the local ring $O$.
The kernel of the composite $A\to O\to K$ is a prime $\mathfrak p$ of $A$.
Over an algebraic closure of $K$ the algebra $D$ becomes the geometric fiber of $C$ at $\mathfrak p$, extended to a larger algebraically closed field.
Over that field the augmentation is the unique homomorphism of algebras to the field, so its kernel is the radical.
Let $(1,e,h,g)$, with $h=D_e-c$, be the radical Hilbert function of this fiber, and write $J_K=J\otimes_OK$.
The dimension of a span of products can be computed after a field extension, so
\[
J_K^4=0,\qquad \dim_KJ_K^3=g,\qquad \dim_KJ_K^2=h+g .
\]

We construct the layers.
Put $W'=J\cap J_K^2$ and $L=J\cap J_K^3$, so that $L\subseteq W'$.
As in Step 4 of the proof of \cref{src:14.9:thm2}, the matrix of the product map $J\otimes_OJ\to J$ in free bases has a diagonal form over the valuation ring $O$, with $h+g$ nonzero entries since $h+g$ is its rank over $K$.
In the corresponding basis of $J$ the $K$-span of the image is spanned by the first $h+g$ basis vectors, and $W'$ is their $O$-span.
So $W'$ is a free direct summand of $J$ of rank $h+g$, and its $K$-span is $J_K^2$.
The products of three elements of $J$ lie in $J\cap J_K^3\subseteq W'$.
The same procedure, applied to the matrix of the triple product map $J\otimes_OJ\otimes_OJ\to W'$, whose rank over $K$ is $g$, shows that $L=W'\cap J_K^3$ is a free direct summand of $W'$ of rank $g$.
Neither procedure needs the nonzero diagonal entries to be units.
Choose a free complement $W$ of $L$ in $W'$ and a free complement $V$ of $W'$ in $J$.
Then
\[
D=O1\oplus V\oplus W\oplus L
\]
with free modules of ranks $1$, $r-1-h-g$, $h$ and $g$.
The rank $r$ is the length $1+e+h+g$ of the geometric fiber, so $V$ has rank $e$.

The products satisfy the inclusions of \cref{src:15.1:def1}.
Since $J$ is an ideal, $VV\subseteq J\cap J_K^2=W\oplus L$ and $VW\subseteq J\cap J_K^3=L$.
The products $WW$ and $L(V\oplus W\oplus L)$ lie in $J_K^4=0$, and they vanish in $D$ because $D$ is torsion-free over the domain $O$.
So $D$ with this decomposition is a structural law of type $(1,e,D_e-c,g)$ over $O$, with $(e,c,g)$ in one of the three ranges.
Nothing is assumed about its quadratic product or its pairing over the residue field of $O$.
By \cref{app:PC2:cor1}(iv) the multiplication tensors of $D$ have asymptotic rank $r$ over $O$.

This holds for every bounded real seminorm of $C$.
The local-to-global formula gives the bound $r$ for the multiplication tensors of $C\otimes_AC$ over $C$, and pure descent along $A\to C$ returns it to $A$.
The lower bound is \eqref{eq:src:4.1}.
\end{proof}

\Cref{app:PC2:cor1}(iv) and (v) and \cref{app:PC2:prop7} are the three assertions of \cref{src:15.3}, in the order in which the theorem states them.

\section{Large top layers with quadratic relations: complete proofs}\label{sec:app:PD}

This appendix contains the complete proof of \cref{src:15.4}, of which \cref{sec:src:15.4} gave an outline.
We keep the notation of \cref{sec:src:15.1}: the numbers $D_e$ and $C_e$, structural laws $A1\oplus V\oplus W\oplus L$ of type $(1,e,h,g)$, the graded quadratic product $\beta$, the pairing $\mu$, the cubic map $\mu\beta$, and $c=D_e-h$.
Throughout the appendix $0\le c\le e$, and we put
\[
M=C_e-ce,\qquad g=M-l,\qquad n=1+e+(D_e-c)+g .
\]
So $l$ is the number of cubic relations that a law of type $(1,e,D_e-c,g)$ has beyond the consequences of its quadratic relations, and $n$ is its length.
We always assume $l\ge0$ and $g\ge1$.

The theorem is about every structural law with onto quadratic product and independent consequences, over every ring.
The proof reaches these laws in three stages.
Firstly, it suffices to treat one family of laws in a normal form, in which chosen monomials are expressed by the remaining ones.
We call them normalized laws.
Their coefficients are the variables of a ring $U$, a polynomial ring over $\Z$ with one determinant inverted.
This reduction is the subject of \cref{sec:app:PD:charts}.

Secondly, the normalized law is exhibited as a limit of the algebra of functions on $n$ points.
The points and the lower terms of the relations that vanish at them are the coordinates of a ring $P$ that contains $U$, and the limit is taken along a parameter $t$ over $P$.
The inclusion of $U$ in $P$ is pure as an inclusion of abelian groups as soon as, in every characteristic, there is one configuration of points at which a certain Jacobian matrix has full rank.
We call such a configuration a witness.
\Cref{sec:app:PD:tools,sec:app:PD:incidence} carry this out.
Thirdly, witnesses have to be constructed.
For the first band they are points on a product of coordinate grids, and this proves part (i) of the theorem in \cref{sec:app:PD:first-band}.
For the further row of part (ii) they are sparse sets of points on such a grid, some of them moved off the coordinate subspaces of dimension three, and the verification that the Jacobian matrix has full rank is the longest part of the appendix, \cref{sec:app:PD:row}.
The supplementary triples of parameters are treated in \cref{sec:app:PD:triples}.
There the witnesses were found by computation, and a variant of the criterion is used in which the cubic relations are not prescribed but are read off from the points.

Part (iii) of the theorem, the smoothability of the field laws, is proved together with parts (i) and (ii).
Each of the results below that bounds the multiplication rate also contains the corresponding statement on smoothability.

\subsection{Normalized laws and the reduction to them}\label{sec:app:PD:charts}

A structural law with onto quadratic product has $c$ independent quadratic relations.
If its cubic map is onto, it has $l$ cubic relations in addition to the consequences of the quadratic ones.
Locally on the base one can solve the relations for chosen monomials, which we call pivots, and then the law is described by the coefficients of the solved relations and by its top corrections.
We fix the pivots in advance and consider the law in which all these coefficients are independent variables.

We write $B[x]_d$ for the module of forms of degree $d$ in $x_1,\dots,x_e$ with coefficients in a ring $B$, and $B[x]_{\le d}$ for the module of polynomials of degree at most $d$.
The monomials are a basis of these modules.
When $V$ is a free module with basis $x_1,\dots,x_e$ we identify $\Sym^dV$ with $B[x]_d$.

\begin{definition}\label{app:PD:def1}
Pivot data for $(e,c,l)$ consist of a set $N_2\subseteq\{1,\dots,e\}$ of $c$ indices and a set $\mathcal O$ of $l$ cubic monomials, each of which has exponent at most one at every index of $N_2$.
With pivot data we use the following terms.
\begin{enumerate}[label=(\alph*)]
\item The quadratic pivots are the squares $x_i^2$ with $i\in N_2$.
The other $D_e-c$ quadratic monomials are called nonpivot, and their set is denoted by $\mathcal N$.
\item The consequence pivots are the cubic monomials $x_jx_i^2$ with $i\in N_2$ and $1\le j\le e$.
They are the cubic monomials whose exponent at some index of $N_2$ is at least two.
A cubic monomial has exponent at least two at no more than one index, so these are $ce$ distinct monomials.
The other $M$ cubic monomials are called admissible.
\item The elements of $\mathcal O$ are admissible; we call them the omitted cubics.
The other $g=M-l$ admissible cubics are called selected, and their set is denoted by $\mathcal B_3$.
\item The evaluation basis $\mathcal B$ consists of the monomials of degree at most one, the nonpivot quadratic monomials and the selected cubics.
It has $n$ elements.
\end{enumerate}
\end{definition}

For given pivot data we introduce three families of variables: $q_{i,m}$ for $i\in N_2$ and $m\in\mathcal N$, then $r_{o,m}$ for $o\in\mathcal O$ and $m\in\mathcal B_3$, and $\tau_{i,m}$ for $i\in N_2$ and $m\in\mathcal B_3$.
They are the coefficients of the forms
\[
Q_i=x_i^2-\sum_{m\in\mathcal N}q_{i,m}\,m,\qquad
R_o=o-\sum_{m\in\mathcal B_3}r_{o,m}\,m,\qquad
T_i=\sum_{m\in\mathcal B_3}\tau_{i,m}\,m .
\]
The $Q_i$ will be the quadratic relations, the $R_o$ the further cubic relations, and the $T_i$ the top corrections.
Let $\Delta$ be the determinant of the square matrix of size $ce$ whose rows are the cubic forms $x_jQ_i$, with $i\in N_2$ and $1\le j\le e$, and whose columns are the consequence pivots; the entry is the coefficient of the pivot in the form.
It is a polynomial in the $q_{i,m}$ with integer coefficients.
When all $q_{i,m}$ are zero the matrix is the identity, so the constant term of $\Delta$ is $1$.
In particular $\Delta$ is not zero modulo any prime number.
We put
\[
U=\Z\bigl[q_{i,m},\,r_{o,m},\,\tau_{i,m}\bigr]\bigl[\Delta^{-1}\bigr].
\]
It is a domain, and $U/pU$ is a domain for every prime number $p$.
When $c=0$ there are no variables $q$ and $\tau$, and $\Delta=1$.

\begin{lemma}\label{app:PD:lem1}
Over $U$ the cubic forms decompose as
\begin{equation}\label{eq:PD:cubic-decomposition}
U[x]_3=\Bigl(\bigoplus_{i\in N_2}\bigoplus_{j=1}^{e}U\,x_jQ_i\Bigr)\oplus\Bigl(\bigoplus_{o\in\mathcal O}U\,R_o\Bigr)\oplus\Bigl(\bigoplus_{m\in\mathcal B_3}U\,m\Bigr).
\end{equation}
\end{lemma}

\begin{proof}
Order the cubic monomials so that the consequence pivots come first, then the omitted cubics, then the selected cubics.
The forms $x_jQ_i$, $R_o$ and $m\in\mathcal B_3$, in this order, are $C_e$ elements of $U[x]_3$.
The form $R_o$ involves $o$ and selected cubics only.
So the matrix of the coefficients of these forms is block triangular.
Its diagonal blocks are the matrix that defines $\Delta$ and two identity matrices.
Its determinant is $\Delta$, a unit of $U$.
Hence the forms are a basis of $U[x]_3$.
\end{proof}

Let
\[
\pi\colon U[x]_3\longrightarrow\bigoplus_{m\in\mathcal B_3}U\,m,\qquad \pi(\mu)=\sum_{m\in\mathcal B_3}s_m(\mu)\,m,
\]
be the projection along the first two summands of \eqref{eq:PD:cubic-decomposition}.
For a cubic form $\mu$ the element $\pi(\mu)$ is the reduction of $\mu$ modulo the consequences $x_jQ_i$ of the quadratic relations and the cubic relations $R_o$, and the coefficients $s_m(\mu)\in U$ are its coordinates.

The normalized law for the given pivot data is the following algebra $C_U$ over $U$.
As a module it is free with basis $\mathcal B$, and we write the basis elements as the monomials themselves.
We put $V=\bigoplus_jUx_j$, $W=\bigoplus_{m\in\mathcal N}Um$ and $L=\bigoplus_{m\in\mathcal B_3}Um$.
The element $1$ is the unit, and the products of the other basis elements are
\begin{equation}\label{eq:PD:normalized-law}
\begin{aligned}
x_j\cdot x_k&=x_jx_k &&\text{if }x_jx_k\in\mathcal N,\\
x_i\cdot x_i&=\sum_{m\in\mathcal N}q_{i,m}\,m+T_i &&\text{if }i\in N_2,\\
x_j\cdot m&=\pi(x_jm) &&\text{if }m\in\mathcal N,
\end{aligned}
\end{equation}
while all products of two elements of $W\oplus L$, and of an element of $V$ with an element of $L$, are zero.
The second line says that the relation $Q_i=T_i$ holds in $C_U$.
A normalized law over a ring $B$ is the base change of $C_U$ along a homomorphism $U\to B$.

\begin{lemma}\label{app:PD:lem2}
The algebra $C_U$ with the decomposition $U1\oplus V\oplus W\oplus L$ is a structural law of type $(1,e,D_e-c,g)$.
Its quadratic product is onto, the forms $Q_i$ are a basis of the kernel of $\beta$, and it satisfies the condition of independent consequences.
Its cubic map is $\pi$, and its top corrections are $T_i$ on the quadratic pivot $x_i^2$ and zero on the nonpivot quadratic monomials.
\end{lemma}

\begin{proof}
The products \eqref{eq:PD:normalized-law} satisfy $VV\subseteq W\oplus L$, $VW\subseteq L$, $W^2=0$ and $L(V\oplus W\oplus L)=0$.
The graded quadratic product $\beta\colon U[x]_2\to W$ sends a nonpivot monomial to itself and $x_i^2$ to $\sum_mq_{i,m}m$.
It is onto, and $\beta(Q_i)=0$.
An element of the kernel of $\beta$ differs from a combination of the $Q_i$ by a combination of nonpivot monomials that lies in the kernel, and such a combination is zero.
So the $Q_i$ are a basis of the kernel.

By \cref{sec:src:15.1} it remains to see that the cubic array is symmetric.
Let $x_j,x_k,x_s$ be three generators.
If $x_jx_k$ is nonpivot, then $(x_j\cdot x_k)\cdot x_s=\pi(x_jx_kx_s)$.
If $j=k=i\in N_2$, then, since $x_s$ annihilates $T_i\in L$,
\[
(x_i\cdot x_i)\cdot x_s=\sum_{m\in\mathcal N}q_{i,m}\,\pi(x_sm)=\pi\bigl(x_s(x_i^2-Q_i)\bigr)=\pi(x_sx_i^2),
\]
because $\pi$ vanishes on $x_sQ_i$.
In both cases the triple product is the value of $\pi$ at the cubic monomial $x_jx_kx_s$.
So the cubic array is the linear map $\pi$ on cubic forms, which is symmetric, and $C_U$ is a structural law with cubic map $\pi$.

The multiples $x_jQ_i$ of the quadratic relations have the coefficient matrix that defines $\Delta$ on the consequence pivots.
Since $\Delta$ is a unit of $U$, these $ce$ cubic forms stay linearly independent over every residue field of $U$.
This is the condition of independent consequences.
\end{proof}

The cubic map $\pi$ of a normalized law is onto.
The laws of \cref{src:15.4} are more general in three respects.
Their quadratic relations need not have squares as pivots, their cubic map may have any rank, and the base ring is arbitrary.
We now show that nevertheless a bound for the normalized law implies the bound for all of them.
The argument uses an auxiliary family of laws, in which the pivots of the quadratic relations are arbitrary monomials and the cubic map is not normalized.

Let $\Pi_2$ be a set of $c$ quadratic monomials and $\Pi_3$ a set of $ce$ cubic monomials, and let $\mathcal N'$ be the set of the quadratic monomials outside $\Pi_2$.
Take variables $q'_{p,m}$ for $p\in\Pi_2$ and $m\in\mathcal N'$, variables $\phi_{s,\mu}$ for $1\le s\le g$ and for the cubic monomials $\mu$ outside $\Pi_3$, and variables $\tau'_{p,s}$ for $p\in\Pi_2$ and $1\le s\le g$.
Put $Q'_p=p-\sum_{m\in\mathcal N'}q'_{p,m}m$, and let $\Delta'$ be the determinant of the coefficients of the $ce$ cubic forms $x_jQ'_p$ at the monomials of $\Pi_3$.
We consider only pairs $(\Pi_2,\Pi_3)$ for which the polynomial $\Delta'$ is not zero, and put
\[
U'=\Z\bigl[q'_{p,m},\,\phi_{s,\mu},\,\tau'_{p,s}\bigr]\bigl[\Delta'^{-1}\bigr].
\]
As in \cref{app:PD:lem1}, the forms $x_jQ'_p$ together with the cubic monomials outside $\Pi_3$ are a basis of $U'[x]_3$.
So there is a unique linear map
\[
\Phi=(\Phi_1,\dots,\Phi_g)\colon U'[x]_3\longrightarrow U'^{\,g}
\]
with $\Phi_s(\mu)=\phi_{s,\mu}$ for every cubic monomial $\mu$ outside $\Pi_3$ and $\Phi(x_jQ'_p)=0$ for all $j$ and $p$.
Let $C'$ be the free $U'$-module with basis $1$, $x_1,\dots,x_e$, elements $w_m$ for $m\in\mathcal N'$, and $\ell_1,\dots,\ell_g$, with unit $1$ and with the products
\begin{equation}\label{eq:PD:chart-law}
\begin{aligned}
x_j\cdot x_k&=w_{x_jx_k} &&\text{if }x_jx_k\in\mathcal N',\\
x_j\cdot x_k&=\sum_{m\in\mathcal N'}q'_{p,m}\,w_m+\sum_{s=1}^{g}\tau'_{p,s}\,\ell_s &&\text{if }x_jx_k=p\in\Pi_2,\\
x_j\cdot w_m&=\sum_{s=1}^{g}\Phi_s(x_jm)\,\ell_s ,
\end{aligned}
\end{equation}
all other products of basis elements different from $1$ being zero.
The computation in the proof of \cref{app:PD:lem2} shows that the cubic array of these products is $\Phi$.
So $C'$ is a structural law of type $(1,e,D_e-c,g)$ over $U'$, with onto quadratic product and independent consequences.
We call it the law of the chart $(\Pi_2,\Pi_3)$.
Its cubic map $\Phi$ can have any rank after specialization.

\begin{lemma}\label{app:PD:lem3}
Let $A$ be a local ring and let $C$ be a structural law of type $(1,e,D_e-c,g)$ over $A$ with onto quadratic product and independent consequences.
Then there are a pair $(\Pi_2,\Pi_3)$ and a homomorphism $U'\to A$ such that $C$ is isomorphic, as an $A$-algebra, to the base change of the law $C'$ of the chart $(\Pi_2,\Pi_3)$.
\end{lemma}

\begin{proof}
Let $C=A1\oplus V\oplus W\oplus L$, choose a basis $x_1,\dots,x_e$ of $V$ and a basis $\ell_1,\dots,\ell_g$ of $L$, and let $\kappa$ be the residue field of $A$.

Step 1 (the quadratic relations).
The map $\beta\colon A[x]_2\to W$ is onto and $W$ is free of rank $D_e-c$.
Over $\kappa$ some $D_e-c$ quadratic monomials have linearly independent images.
The corresponding minor of the matrix of $\beta$ is a unit of $A$, since $A$ is local.
Let $\mathcal N'$ be the set of these monomials and $\Pi_2$ the set of the other $c$ quadratic monomials.
The elements $\beta(m)$ with $m\in\mathcal N'$ are a basis of $W$.
For $p\in\Pi_2$ write $\beta(p)=\sum_{m\in\mathcal N'}q'_{p,m}\beta(m)$ with $q'_{p,m}\in A$, and put $Q'_p=p-\sum_mq'_{p,m}m$.
As in the proof of \cref{app:PD:lem2}, the forms $Q'_p$ are a basis of the kernel of $\beta$.

Step 2 (the consequences).
By the condition of independent consequences the $ce$ cubic forms $x_jQ'_p$ are linearly independent over $\kappa$.
So some minor of size $ce$ of their coefficient matrix is a unit of $A$.
Let $\Pi_3$ be the set of the cubic monomials of its columns.
The polynomial $\Delta'$ of the pair $(\Pi_2,\Pi_3)$ takes a unit value at the $q'_{p,m}$; in particular it is not the zero polynomial.

Step 3 (new lifts of the quadratic layer).
For a quadratic monomial $m=x_jx_k$ let $m(x)\in W\oplus L$ be the product of $x_j$ and $x_k$ in $C$.
Its component in $W$ is $\beta(m)$.
Let $W'$ be the submodule spanned by the elements $m(x)$ with $m\in\mathcal N'$.
Since the $\beta(m)$ are a basis of $W$, the elements $m(x)$ are a basis of $W'$, and $W'\oplus L=W\oplus L$.
The decomposition $A1\oplus V\oplus W'\oplus L$ again satisfies the conditions of a structural law, because $W'\subseteq W\oplus L$, so that $VW'\subseteq L$ and $W'W'=0$.
For $p\in\Pi_2$ the element $p(x)-\sum_mq'_{p,m}\,m(x)$ has component $\beta(Q'_p)=0$ in $W$.
It therefore lies in $L$, and we write it as $\sum_s\tau'_{p,s}\ell_s$.

Step 4 (the cubic map).
Let $\Phi_C\colon A[x]_3\to L$ be the cubic map of $C$, so that the product of three generators is the value of $\Phi_C$ at their monomial.
For $m\in\mathcal N'$ we have $x_j\cdot m(x)=\Phi_C(x_jm)$.
The map $\Phi_C$ vanishes on $x_jQ'_p$, because $x_j$ annihilates the element $\sum_s\tau'_{p,s}\ell_s$ of $L$.

Define $U'\to A$ by sending the variables $q'_{p,m}$ and $\tau'_{p,s}$ to the elements found in Steps 1 and 3, and $\phi_{s,\mu}$ to the coordinate of $\Phi_C(\mu)$ at $\ell_s$.
The image of $\Delta'$ is a unit by Step 2.
The image of $\Phi$ under this homomorphism and the map $\Phi_C$ agree on the cubic monomials outside $\Pi_3$ and both vanish on the forms $x_jQ'_p$, so they are equal.
Comparing Steps 1, 3 and 4 with \eqref{eq:PD:chart-law}, we see that the linear map from the base change of $C'$ to $C$ that sends $1$, $x_j$, $w_m$, $\ell_s$ to $1$, $x_j$, $m(x)$, $\ell_s$ is an isomorphism of algebras.
\end{proof}

The next lemma compares the law of a chart with the normalized law.
On the open part of the chart where the pivots of the given pivot data can be used, the two laws agree, and this open part is large enough for descent.

\begin{lemma}\label{app:PD:lem4}
Fix pivot data $(N_2,\mathcal O)$ for $(e,c,l)$ and a chart $(\Pi_2,\Pi_3)$.
There is a nonzero element $\delta\in U'$ with the following properties.
\begin{enumerate}[label=(\roman*)]
\item Over $U'[\delta^{-1}]$ the law $C'$ is isomorphic to a normalized law for $(N_2,\mathcal O)$.
\item For every algebraically closed field $k$ such that $\Delta'$ is not zero in $k[q']$, the element $\delta$ is not zero in $U'\otimes k$.
\item The inclusion $U'\subseteq U'[\delta^{-1}]$ is pure as an inclusion of abelian groups.
\end{enumerate}
\end{lemma}

\begin{proof}
We define $\delta=\delta_1\delta_2\delta_3$ as a product of three determinants.
Let $\delta_1$ be the determinant of the square matrix of size $c$ formed by the coefficients of the forms $Q'_p$, $p\in\Pi_2$, at the squares $x_i^2$, $i\in N_2$.
Let $\delta_2$ be the determinant of the square matrix of size $ce$ formed by the coefficients of the cubic forms $x_jQ'_p$ at the consequence pivots $x_jx_i^2$ of $N_2$.
Let $\delta_3$ be the determinant of the square matrix of size $g$ with entries $\Phi_s(m)$, for $1\le s\le g$ and $m\in\mathcal B_3$.
Here $\delta_1$ and $\delta_2$ are polynomials in the $q'_{p,m}$, and $\delta_3\in U'$.

(i) Put $B=U'[\delta^{-1}]$ and work over $B$.
Let $G$ be the inverse of the matrix that defines $\delta_1$, and put $Q''_i=\sum_pG_{ip}Q'_p$ for $i\in N_2$.
The forms $Q''_i$ are a basis of the kernel of the quadratic product $\beta'$ of $C'$, and $Q''_i=x_i^2-\sum_{m\in\mathcal N}q''_{i,m}m$ for certain $q''_{i,m}\in B$, where $\mathcal N$ is the set of nonpivot quadratic monomials of $N_2$.
The cubic forms $x_jQ''_i$ are obtained from the forms $x_jQ'_p$ by the matrix $G\otimes I_e$, where $I_e$ is the identity matrix of size $e$.
So the determinant of their coefficients at the consequence pivots of $N_2$ is $\det(G)^e\delta_2=\delta_1^{-e}\delta_2$, a unit of $B$.
This is the value of $\Delta$ at the $q''_{i,m}$.

Since $\delta_3$ is a unit, the elements $\Phi(m)$ with $m\in\mathcal B_3$ are a basis of $B^g$.
For $o\in\mathcal O$ write $\Phi(o)=\sum_{m\in\mathcal B_3}r''_{o,m}\Phi(m)$.
Then $\Phi$ vanishes on $R''_o=o-\sum_mr''_{o,m}m$, and it vanishes on the forms $x_jQ''_i$.
By \cref{app:PD:lem1}, applied to the values $q''$, $r''$, these forms and the selected cubics are a basis of $B[x]_3$.
Hence
\begin{equation}\label{eq:PD:Phi-pi}
\Phi(\mu)=\sum_{m\in\mathcal B_3}s''_m(\mu)\,\Phi(m)\qquad\text{for every cubic form }\mu,
\end{equation}
where the $s''_m(\mu)$ are the coordinates of the projection $\pi$ for the values $q''$, $r''$.

As in Step 3 of the proof of \cref{app:PD:lem3}, let $m(x)$ be the product in $C'$ of the two generators of a quadratic monomial $m$.
The quadratic forms decompose as the direct sum of the kernel of $\beta'$ and of the span of $\mathcal N$, and $\beta'$ is onto.
So the elements $m(x)$ with $m\in\mathcal N$ together with $\ell_1,\dots,\ell_g$ are a basis of the sum of the quadratic layer and the top layer of $C'$.
For $i\in N_2$ the element $x_i\cdot x_i-\sum_{m\in\mathcal N}q''_{i,m}\,m(x)$ has zero image under $\beta'$, so it lies in the top layer, and we write it as $\sum_{m\in\mathcal B_3}\tau''_{i,m}\Phi(m)$, where we identify the top layer with $B^g$ by the basis $\ell_s$.
Let $U\to B$ be the homomorphism that sends $q_{i,m}$, $r_{o,m}$, $\tau_{i,m}$ to $q''_{i,m}$, $r''_{o,m}$, $\tau''_{i,m}$.
Consider the linear map from $C_U\otimes_UB$ to $C'\otimes_{U'}B$ that sends $1$ to $1$, $x_j$ to $x_j$, a nonpivot monomial $m\in\mathcal N$ to $m(x)$, and a selected cubic $m\in\mathcal B_3$ to $\Phi(m)$.
It maps a basis to a basis.
It respects the three kinds of products in \eqref{eq:PD:normalized-law}: the first by the definition of $m(x)$, the second by the definition of the $\tau''_{i,m}$, and the third because $x_j\cdot m(x)=\Phi(x_jm)$ and by \eqref{eq:PD:Phi-pi}.
All other products vanish on both sides.
So it is an isomorphism of algebras, which proves (i).

(ii) Let $k$ be an algebraically closed field such that $\Delta'\ne0$ in $k[q']$.
The ring $U'\otimes k$ is a domain, a polynomial ring over $k$ with $\Delta'$ inverted.
It suffices to find one homomorphism $U'\to k$ under which $\delta_1$, $\delta_2$ and $\delta_3$ have nonzero images.

The subspaces $K$ of dimension $c$ of $k[x]_2$ are the points of a Grassmannian, which is an irreducible variety.
The condition that the cubic forms $x_jQ$ with $Q\in K$ span a space of dimension $ce$ defines an open subset.
Inside it, consider the set $\mathcal G'$ of the subspaces that have a basis of the form $Q'_p=p-\sum_{m\in\mathcal N'}q'_{p,m}m$, $p\in\Pi_2$, for which $\Delta'\ne0$, and the set $\mathcal G''$ of the subspaces that have a basis of the form $x_i^2-\sum_{m\in\mathcal N}q_{i,m}m$, $i\in N_2$, for which $\Delta\ne0$.
Both are open in the Grassmannian.
The first is not empty because $\Delta'$ is a nonzero polynomial over the infinite field $k$.
The second contains the span of the squares $x_i^2$, $i\in N_2$.
Two nonempty open subsets of an irreducible variety meet.
Let $K$ be a common point and let $q'_{p,m}\in k$ be the coefficients of its basis of the first form.
At these values $\Delta'\ne0$.
Moreover $\delta_1\ne0$, because $K$ has a basis of the second form, and $\delta_2\ne0$, because the value of $\Delta$ at that basis is $\delta_1^{-e}\delta_2$, as in (i).

For this $K$, the admissible cubics of $N_2$ are a basis of $k[x]_3$ modulo the span of the forms $x_jQ$, $Q\in K$.
In particular the selected cubics are linearly independent modulo this span.
So there is a linear map $k[x]_3\to k^g$ that vanishes on this span and maps the $g$ selected cubics to a basis of $k^g$.
Its values at the cubic monomials outside $\Pi_3$ are the values that we assign to the $\phi_{s,\mu}$.
The map is then the specialization of $\Phi$, and $\delta_3\ne0$.
The $\tau'_{p,s}$ are sent to zero.
This proves (ii).

(iii) The ring $U'[\delta^{-1}]$ is a localization of a polynomial ring over $\Z$, hence torsion-free.
By (ii) for an algebraic closure of $\Q$, the element $\delta$ is not zero, so $U'$ is a subring of $U'[\delta^{-1}]$.
Let $p$ be a prime number.
If $\Delta'$ is zero modulo $p$, then $U'/pU'=0$, and the map $U'/pU'\to U'[\delta^{-1}]/p$ is injective for trivial reasons.
Otherwise $U'/pU'$ is a domain, and $\delta$ is not zero in it by (ii) for an algebraic closure of $\F_p$.
Then $U'/pU'\to U'[\delta^{-1}]/p$ is the localization of a domain at a nonzero element, which is injective.
\Cref{src:14.8:lem1} gives the purity.
\end{proof}

We can now state the reduction.
It is used three times below, for the three kinds of witnesses.

\begin{proposition}\label{app:PD:prop1}
Fix pivot data $(N_2,\mathcal O)$ for $(e,c,l)$.
\begin{enumerate}[label=(\roman*)]
\item Suppose that the normalized law $C_U$ has multiplication rate at most $n$ over $U$, that is, $\tR_U(M_{C_U}^{(m)})\le n$ for every fixed $m\ge3$.
Then every structural law of type $(1,e,D_e-c,g)$ with onto quadratic product and independent consequences, over every nonzero commutative ring, has optimal multiplication rate.
Its top corrections and the rank of its cubic map are arbitrary.
\item Suppose that for every algebraically closed field $k$ every normalized law over $k$ is smoothable.
Then every structural law of type $(1,e,D_e-c,g)$ over a field with onto quadratic product and independent consequences is geometrically smoothable.
\end{enumerate}
\end{proposition}

\begin{proof}
(i) Let $C$ be such a law over a nonzero ring $A$.
The lower bound for the rate is \eqref{eq:src:4.1}.
For the upper bound, the formula of \cref{src:3.1} shows that it suffices to bound the rate of $C\otimes_AA_{\mathfrak m}$ over the local ring $A_{\mathfrak m}$, for every maximal ideal $\mathfrak m$ of $A$.
This algebra is again a structural law with onto quadratic product and independent consequences, since the residue fields of $A_{\mathfrak m}$ are residue fields of $A$.
By \cref{app:PD:lem3} it is a base change of the law $C'$ of a chart $(\Pi_2,\Pi_3)$.
Base change does not increase the asymptotic rank, so it suffices to show that $C'$ has rate at most $n$ over $U'$.
Let $\delta$ be as in \cref{app:PD:lem4}.
Over $U'[\delta^{-1}]$ the law $C'$ is a base change of $C_U$, so its rate there is at most $n$ by hypothesis.
The inclusion $U'\subseteq U'[\delta^{-1}]$ is pure as an inclusion of abelian groups, and \cref{src:2.5} gives the bound over $U'$.
In this argument the determinant $\delta$ is inverted in the ring of the chart only.
No condition is imposed on the image of $\delta$ in $A_{\mathfrak m}$, which may be zero; this is the case, for instance, when the cubic map of $C$ is not onto.

(ii) Let $C$ be such a law over a field, and let $k$ be an algebraic closure of this field.
The base change of $C$ to $k$ is a structural law with onto quadratic product and independent consequences, so by \cref{app:PD:lem3} it is isomorphic to the base change of the law $C'$ of a chart along a homomorphism $u_0\colon U'\to k$.
The homomorphisms $U'\to k$ are the points of the open subset $\Delta'\ne0$ of an affine space over $k$, an irreducible variety $\mathcal W$.
The structure constants of $C'$ in its basis are elements of $U'$, so they define a regular map from $\mathcal W$ to the set $\mathcal H_n(k)$ of laws of rank $n$ over $k$.
The smoothable laws form a closed subset of $\mathcal H_n(k)$, and so the points of $\mathcal W$ whose law is smoothable form a closed subset $\mathcal W_{\mathrm{sm}}$.
By \cref{app:PD:lem4}(ii) the subset of $\mathcal W$ where $\delta\ne0$ is open and not empty, hence dense.
At a point of this subset the law is isomorphic to a normalized law over $k$, by \cref{app:PD:lem4}(i), and is smoothable by hypothesis.
So $\mathcal W_{\mathrm{sm}}$ is closed and dense, and it is all of $\mathcal W$.
In particular the law at $u_0$ is smoothable.
\end{proof}

\subsection{Four tools}\label{sec:app:PD:tools}

The degenerations of \cref{sec:src:15.2} were families over a polynomial ring $P[t]$.
To obtain arbitrary top corrections we shall move the points with $t$, and the moved points are power series in $t$ that are not polynomials in general.
We therefore need the Laurent specialization lemma, \cref{src:14.9:lem1}, and the passage from a degeneration to smoothability for families over a ring of power series.
We also collect the two facts by which the purity of $U\subseteq P$ is proved.

The first lemma is the usual construction of a power series solution of a system of equations whose Jacobian is invertible.
We state it for several parameters, because it is used once with the single parameter $t$ and once with the parameters of a configuration.
No assumption is made on the ring $B$; in particular it need not be a field or a domain.

\begin{lemma}\label{app:PD:lem5}
Let $B$ be a commutative ring, let $\mathfrak S=B[[s_1,\dots,s_m]]$, and let $F_1,\dots,F_N$ be polynomials in $y_1,\dots,y_N$ with coefficients in $\mathfrak S$.
Let $y^{(0)}\in B^N$ be such that $F_i(y^{(0)})$ has zero constant term for every $i$, and such that the constant term of the Jacobian determinant $\det(\partial F_i/\partial y_j)(y^{(0)})$ is a unit of $B$.
Then there is a unique $y\in\mathfrak S^N$ with constant term $y^{(0)}$ and $F_i(y)=0$ for all $i$.
\end{lemma}

\begin{proof}
Let $\mathfrak n$ be the ideal of $\mathfrak S$ generated by $s_1,\dots,s_m$, and let $J_0$ be the matrix over $B$ of the constant terms of $(\partial F_i/\partial y_j)(y^{(0)})$.
It is invertible.
We show by induction on $k\ge0$ that there is a vector $y^{(k)}$ of polynomials of degree at most $k$ in $s$, unique with these properties, such that $y^{(k)}$ has constant term $y^{(0)}$ and $F(y^{(k)})\equiv0$ modulo $\mathfrak n^{k+1}$.
For $k=0$ this is the hypothesis.
Let $k\ge1$.
A solution of degree at most $k$ reduces modulo $\mathfrak n^k$ to the solution of degree at most $k-1$, so by uniqueness it has the form $y^{(k-1)}+\eta$ with $\eta$ a vector of forms of degree $k$ in $s$.
By Taylor expansion of the polynomials $F_i$,
\[
F\bigl(y^{(k-1)}+\eta\bigr)\equiv F\bigl(y^{(k-1)}\bigr)+J_0\,\eta\pmod{\mathfrak n^{k+1}},
\]
because the terms of higher order in $\eta$ lie in $\mathfrak n^{2k}$ and the entries of the Jacobian matrix at $y^{(k-1)}$ differ from those of $J_0$ by elements of $\mathfrak n$.
The vector $F(y^{(k-1)})$ lies in $\mathfrak n^k$.
Let $\rho$ be its part of degree $k$.
The condition on $\eta$ is $J_0\eta=-\rho$, which has the unique solution $\eta=-J_0^{-1}\rho$.
The vectors $y^{(k)}$ are the truncations of one vector $y$ of power series, and $y$ is the solution.
\end{proof}

The second lemma is \cref{src:14.9:lem1} with power series in place of polynomials.
The proof is the same extraction of a coefficient.
The only change is that the leg vectors are now power series, and they are cut off at the order beyond which they cannot contribute.

\begin{lemma}\label{app:PD:lem6}
Let $B$ be a nonzero commutative ring, and write $B((t))$ for the ring $B[[t]][t^{-1}]$ of Laurent series.
If $T(t)$ is a tensor of fixed format over $B[[t]]$ and its asymptotic rank over $B((t))$ is at most $r$, then $\tR_B(T(0))\le r$.
\end{lemma}

\begin{proof}
Let $m$ be the order of the tensor and fix $\epsilon>0$.
Choose a block $k$ and a decomposition of $T(t)^{\otimes k}$ over $B((t))$ into $b$ pure tensors, with $b\le(r+\epsilon)^k$.
Only finitely many negative powers of $t$ occur in the factor vectors.
Clearing them gives
\[
t^{a}\,T(t)^{\otimes k}=\sum_{i=1}^{b}U_{i1}(t)\otimes\cdots\otimes U_{im}(t)
\]
with $a\ge0$ and vectors $U_{ij}(t)$ whose entries are power series in $t$.
The equality holds over $B[[t]]$, because $t$ is not a zero divisor in $B[[t]]$.

Take the $N$th tensor power of this identity and compare the coefficients of $t^{aN}$.
On the left we find $T(0)^{\otimes kN}$.
The right side is a sum of $b^N$ terms, one for each word of length $N$ in the $b$ summands, and the term of a word is a pure tensor whose $m$ leg vectors are power series.
The coefficient of $t^{aN}$ in such a pure tensor does not change when every leg vector is replaced by its truncation to the terms of degree at most $aN$.
Expand the first $m-1$ truncated leg vectors into their coefficients, and for each choice of exponents in these legs take in the last leg the coefficient of the remaining exponent.
This expresses the coefficient of $t^{aN}$ as a sum of at most $(aN+1)^{m-1}$ pure tensors over $B$.
Hence
\[
R_B\bigl(T(0)^{\otimes kN}\bigr)\le b^N(aN+1)^{m-1}.
\]
The number $a$ was fixed before $N$.
Taking $kN$th roots and letting $N$ grow gives $\tR_B(T(0))\le b^{1/k}\le r+\epsilon$, and $\epsilon$ was arbitrary.
\end{proof}

The third lemma is the corresponding statement for smoothability.
A law over a field that is the limit at $t=0$ of a family of split laws, where the family is given by power series, lies in the closure of the split laws.

\begin{lemma}\label{app:PD:lem7}
Let $k$ be an algebraically closed field and let $\mathcal A$ be a commutative algebra over $k[[t]]$ that is free of rank $n$ as a module, with a basis whose first element is the unit.
Suppose that the algebra $\mathcal A\otimes_{k[[t]]}k((t))$ over the field $k((t))$ is isomorphic to $k((t))^n$.
Then the $k$-algebra $\mathcal A/t\mathcal A$ is smoothable.
\end{lemma}

\begin{proof}
For $n=1$ there is nothing to prove, so let $n\ge2$.
The structure constants of $\mathcal A$ in the given basis are power series $c_{ij}^{l}(t)\in k[[t]]$, and their constant terms are the structure constants of $\mathcal A/t\mathcal A$.
Let $F$ be a polynomial over $k$ in the structure constants of laws of rank $n$ that vanishes at every split law over $k$.
We show that $F$ vanishes at the law of $\mathcal A/t\mathcal A$.
This places the law in the Zariski closure of the split laws, as \cref{src:4.1:def1} requires.

Recall from \cref{sec:src:4.1} the ring $P_n$ of the parameters of split laws.
Its points with values in a field $K$ are the invertible matrices over $K$ with first column all one, and such a matrix gives the split law of $K^n$ in the basis formed by its columns.
The image of $F$ in $P_n\otimes k$ is a regular function on an open subset of an affine space over $k$ that vanishes at every point with coordinates in $k$.
Since $k$ is infinite, this function is zero.
So $F$ vanishes at every split law over every field that contains $k$.
Over $K=k((t))$ the law with structure constants $c_{ij}^{l}(t)$ is split: an isomorphism of $\mathcal A\otimes K$ with $K^n$ carries the basis to the columns of an invertible matrix, and the first column is the unit of $K^n$.
Therefore $F(c(t))=0$ in $K$.
This is an identity between power series, and its constant term is $F(c(0))=0$.
\end{proof}

The fourth tool is the criterion by which the extensions $U\subseteq P$ below are shown to be pure.
The rings $P$ will be built from algebras of the following kind.
Let $R$ be a ring, let $F_1,\dots,F_N$ be polynomials in $N$ variables $y_1,\dots,y_N$ over $R$, let $J=\det(\partial F_i/\partial y_j)$ be their Jacobian determinant, and let $h\in R[y]$.
Then the $R$-algebra
\begin{equation}\label{eq:PD:standard-etale}
\bigl(R[y_1,\dots,y_N]/(F_1,\dots,F_N)\bigr)\bigl[(Jh)^{-1}\bigr]
\end{equation}
is flat over $R$.
This is the Jacobian criterion: an algebra presented by as many equations as variables, with invertible Jacobian determinant, is smooth of relative dimension zero, that is, \'etale, and smooth algebras are flat \cite{Stacks}.
The criterion does not say that the algebra is nonzero, and it does not require the solutions of the equations to form an irreducible variety or to have a rational parametrization.

\begin{lemma}\label{app:PD:lem8}
Let $U$ be a domain of characteristic zero such that $U/pU$ is a domain for every prime number $p$.
Let $P$ be a flat $U$-algebra such that $P\otimes\Q\ne0$ and $P/pP\ne0$ for every prime number $p$.
Then $U\to P$ is injective and pure as an inclusion of abelian groups.
Moreover $U\otimes k\to P\otimes k$ is injective for every field $k$.
\end{lemma}

\begin{proof}
Multiplication by a nonzero integer is injective on $U$, hence on the flat $U$-module $P$.
So $P$ is torsion-free as an abelian group.

Let $F$ be $\Q$ or $\F_p$, and write $U_F=U\otimes F$ and $P_F=P\otimes F$.
Then $U_F$ is a domain, $P_F$ is a flat $U_F$-module, and $P_F\ne0$.
Let $u\in U_F$ be nonzero.
Multiplication by $u$ is injective on $U_F$, hence on $P_F$ by flatness.
Since $1\ne0$ in $P_F$, the image $u\cdot1$ of $u$ in $P_F$ is not zero.
So $U_F\to P_F$ is injective.
For $F=\Q$ this shows that $U\to P$ is injective, because $U$ embeds in $U\otimes\Q$.
For $F=\F_p$ it is the hypothesis of \cref{src:14.8:lem1}, which gives the purity.
A field $k$ is flat over its prime field $F$, so $U\otimes k\to P\otimes k$, which is obtained from $U_F\to P_F$ by the base change from $F$ to $k$, is injective as well.
\end{proof}

\subsection{The incidence of points and relations}\label{sec:app:PD:incidence}

We now build the extension $P$ of $U$ over which the normalized law is a limit of split algebras.
The idea is that of the proof of \cref{src:15.1}.
Take $n$ points of affine space of dimension $e$ at which the monomials of the evaluation basis $\mathcal B$ have independent values.
Their algebra of functions is split, and it has the basis formed by the values of these monomials.
The points are required to lie on $c$ hypersurfaces of degree two and $l$ hypersurfaces of degree three whose leading forms are the relations $Q_i$ and $R_o$.
When the points are contracted to the origin, the leading forms become relations of the limit algebra.
The lower terms of the hypersurfaces are free.
They are further variables, and without them the points could not be chosen in general position.

Fix pivot data $(N_2,\mathcal O)$ for $(e,c,l)$ and let $U$ be the ring of \cref{sec:app:PD:charts}.

\begin{definition}\label{app:PD:def2}
The variables of the incidence are the following.
Firstly, the coordinates $z_{a,i}$, for $1\le a\le n$ and $1\le i\le e$, of $n$ points $z_a=(z_{a,1},\dots,z_{a,e})$.
Secondly, for each $i\in N_2$ the coefficients $d_{i,m}$ of a polynomial $D_i=\sum_md_{i,m}m$ of degree at most one, and for each $o\in\mathcal O$ the coefficients $d_{o,m}$ of a polynomial $D_o=\sum_md_{o,m}m$ of degree at most two; here $m$ runs over the monomials of the degrees in question.
We call $D_i$ and $D_o$ the lower terms, and we call
\[
G_i=Q_i+D_i\quad(i\in N_2),\qquad G_o=R_o+D_o\quad(o\in\mathcal O)
\]
the affine relations.
Let $\mathbf y$ be the list of all these variables; their number is $ne+c(e+1)+l(1+e+D_e)$.
The incidence equations are the $n(c+l)$ equations
\[
G_\theta(z_a)=0\qquad(\theta\in N_2\sqcup\mathcal O,\ 1\le a\le n).
\]
The evaluation matrix $E$ is the square matrix of size $n$ with entries $m(z_a)$, with rows indexed by the points and columns by $m\in\mathcal B$.
For a set $\Sigma$ of $n(c+l)$ of the variables $\mathbf y$, let $J_\Sigma$ be the determinant of the matrix of the partial derivatives of the incidence equations with respect to the variables in $\Sigma$, and put
\[
P_\Sigma=\bigl(U[\mathbf y]/(G_\theta(z_a))_{\theta,a}\bigr)\bigl[(J_\Sigma\det E)^{-1}\bigr].
\]
The incidence ring $P$ is the product of the rings $P_\Sigma$ over all $\Sigma$ for which $P_\Sigma\ne0$.

Let $K$ be a field.
A witness over $K$ consists of a homomorphism $U\to K$, of $n$ points of $K^e$ and of lower terms with coefficients in $K$ such that the incidence equations hold, the evaluation matrix is invertible, and the matrix of the partial derivatives of the $n(c+l)$ incidence equations with respect to all the variables $\mathbf y$ has rank $n(c+l)$.
\end{definition}

A homomorphism from $P_\Sigma$ to a ring $B$ is the same thing as a homomorphism $U\to B$ together with points of $B^e$ and lower terms over $B$ that satisfy the incidence equations and for which $J_\Sigma$ and $\det E$ are units of $B$.
We call this a configuration over $B$.
A witness over $K$ is a configuration over $K$ for a suitable $\Sigma$, namely for the columns of a nonzero minor of size $n(c+l)$.
In the leading forms $Q_i$ and $R_o$ the coefficients are those of $U$; they are not among the variables $\mathbf y$.
So the Jacobian condition concerns the motions of the points and the changes of the lower terms while the leading forms are kept fixed.

In the simplest case $\Sigma$ consists of $c+l$ coordinates of each point.
Then the incidence equations of one point involve the variables of $\Sigma$ of this point only, and $J_\Sigma$ is the product of the Jacobian determinants of the $c+l$ affine relations at the $n$ points with respect to the chosen coordinates.
These coordinates are then functions of the other, free coordinates of the point and of the lower terms.
This case suffices for the first band.
For the further row the number $c+l$ of affine relations is $e+1$, one more than the number of coordinates of a point, and $\Sigma$ has to contain coefficients of lower terms.
This is why we allow all $\Sigma$, and why $P$ is a product.

The next lemma is the degeneration.
It is stated over any ring $B$, because we use it for $B=P_\Sigma$, to bound the rate, and for a field, to prove smoothability.
Its hypotheses are slightly weaker than those of a configuration, because in \cref{sec:app:PD:triples} the cubic relations will be read off from the points.

\begin{lemma}\label{app:PD:lem9}
Let $B$ be a nonzero commutative ring.
Suppose given a homomorphism $U\to B$, points $z_1,\dots,z_n\in B^e$ and lower terms $D_i$, $D_o$ with coefficients in $B$, of degree at most one and at most two, with the following properties.
\begin{enumerate}[label=(\alph*)]
\item The incidence equations $G_\theta(z_a)=0$ hold for all $\theta\in N_2\sqcup\mathcal O$ and $1\le a\le n$.
\item The determinant of the evaluation matrix $E$ is a unit of $B$.
\item There are points $z_a(t)\in B[[t]]^e$, and polynomials $D_i(t)$ of degree at most one with coefficients in $B[[t]]$ for $i\in N_2$, which reduce to $z_a$ and to $D_i$ at $t=0$ and satisfy
\begin{equation}\label{eq:PD:moved-solved}
Q_i(z_a(t))+D_i(t)(z_a(t))=t\,T_i(z_a(t))\qquad(i\in N_2,\ 1\le a\le n).
\end{equation}
\end{enumerate}
Here $Q_i$ and $T_i$ have as coefficients the images in $B$ of the variables of $U$.
Let $C_B$ be the normalized law over $B$ defined by the homomorphism $U\to B$.
Then there is a $B[[t]]$-subalgebra $\mathcal A$ of $B[[t]]^n$, with coordinatewise operations, that has a basis $(b_m)_{m\in\mathcal B}$ as a $B[[t]]$-module with the following properties.
\begin{enumerate}[label=(\roman*)]
\item The element $b_1$ is the unit $(1,\dots,1)$.
\item After inverting $t$ the algebra is split: $\mathcal A[t^{-1}]=B((t))^n$.
\item The $B$-linear map $C_B\to\mathcal A/t\mathcal A$ that sends each $m\in\mathcal B$ to the class of $b_m$ is an isomorphism of $B$-algebras.
\end{enumerate}
\end{lemma}

Every configuration $P_\Sigma\to B$ has the properties (a), (b) and (c).
Properties (a) and (b) hold by definition.
For (c), consider the system of $n(c+l)$ equations
\begin{equation}\label{eq:PD:moved}
G_i(z_a)-t\,T_i(z_a)=0\quad(i\in N_2),\qquad G_o(z_a)=0\quad(o\in\mathcal O),\qquad 1\le a\le n,
\end{equation}
over $B[[t]]$, in which the variables of $\Sigma$ are the unknowns and the other variables of $\mathbf y$ are kept at their values in $B$.
At $t=0$ the configuration is a solution, and the Jacobian determinant with respect to $\Sigma$ at this solution is the image of $J_\Sigma$, a unit of $B$.
By \cref{app:PD:lem5}, with the single parameter $t$, the system has a solution in power series whose constant terms are the given values.
Its points $z_a(t)$ and its lower terms $D_i(t)$ satisfy \eqref{eq:PD:moved-solved}, and the degrees of the lower terms do not change.
The lower terms of the cubic relations move as well, but the proof below uses the cubic relations only at $t=0$.

The proof moves the configuration with $t$ so that the points satisfy $Q_i+D_i=t\,T_i$ in place of $Q_i+D_i=0$.
The basis vector $b_m$ is the vector of the values of $m$ at the moved points, multiplied by $t^{\deg m}$.
In this scaling the term $tT_i$ of degree three has the same weight $t^3$ as the square $x_i^2$ multiplied by $t^2$, and this is how the top correction $T_i$ appears at $t=0$.

\begin{proof}
We write $q_{i,m}$, $r_{o,m}$, $\tau_{i,m}$ also for the images in $B$ of the variables of $U$, and $Q_i$, $R_o$, $T_i$ for the forms with these coefficients.

Step 1 (the moved points).
Let $z_a(t)$ and $D_i(t)$ be as in (c), and write $d_{i,m}(t)\in B[[t]]$ for the coefficients of $D_i(t)$.
When $c=0$ condition (c) is empty, and we take $z_a(t)=z_a$.

Step 2 (the module $\mathcal A$).
For a polynomial $f$ in $x_1,\dots,x_e$ with coefficients in $B[[t]]$ let $v_f\in B[[t]]^n$ be the vector of its values at the points $z_a(t)$.
Then $v_{ff'}=v_fv_{f'}$.
The matrix $E(t)$ with the columns $v_m$, $m\in\mathcal B$, has a determinant whose constant term is the image of $\det E$, a unit of $B$.
So $\det E(t)$ is a unit of $B[[t]]$, and the vectors $v_m$, $m\in\mathcal B$, are a basis of $B[[t]]^n$.
Every vector $v_f$ has unique coordinates $\gamma_m(f)\in B[[t]]$ with
\[
v_f=\sum_{m\in\mathcal B}\gamma_m(f)\,v_m .
\]
Put $b_m=t^{\deg m}v_m$ and let $\mathcal A$ be the $B[[t]]$-submodule of $B[[t]]^n$ spanned by the $b_m$.
Since $t$ is not a zero divisor, the $b_m$ are a basis of $\mathcal A$, and they are a basis of $B((t))^n$ over $B((t))$.
This gives (ii), once we know that $\mathcal A$ is a subalgebra, and (i) holds because $b_1=v_1$.
For every polynomial $f$ and every integer $d\ge3$ we have
\begin{equation}\label{eq:PD:scaled-coordinates}
t^dv_f=\sum_{m\in\mathcal B}t^{d-\deg m}\gamma_m(f)\,b_m\in\mathcal A,
\end{equation}
because the degrees of the elements of $\mathcal B$ are at most three.
Modulo $t\mathcal A$ this element is zero if $d\ge4$, and for $d=3$ it is congruent to $\sum_{m\in\mathcal B_3}\gamma_m(f)(0)\,b_m$, where $\gamma_m(f)(0)$ is the constant term.

Step 3 (products of total degree at most two, and at least four).
Let $m,m'\in\mathcal B$ and $d=\deg m+\deg m'$.
Then $b_mb_{m'}=t^dv_{mm'}$.
If $d\le2$ and the monomial $mm'$ belongs to $\mathcal B$, then $b_mb_{m'}=b_{mm'}$.
The only other case with $d\le2$ is $m=m'=x_i$ with $i\in N_2$.
By \eqref{eq:PD:moved-solved} and the definition of $Q_i$,
\[
v_{x_i^2}=\sum_{m\in\mathcal N}q_{i,m}\,v_m-\sum_{\deg m\le1}d_{i,m}(t)\,v_m+t\sum_{m\in\mathcal B_3}\tau_{i,m}\,v_m .
\]
Multiplying by $t^2$ we get
\[
b_{x_i}b_{x_i}=\sum_{m\in\mathcal N}q_{i,m}\,b_m-\sum_{\deg m\le1}t^{2-\deg m}d_{i,m}(t)\,b_m+\sum_{m\in\mathcal B_3}\tau_{i,m}\,b_m .
\]
This lies in $\mathcal A$, and modulo $t\mathcal A$ it is $\sum_{m\in\mathcal N}q_{i,m}b_m+\sum_{m\in\mathcal B_3}\tau_{i,m}b_m$, in agreement with the second line of \eqref{eq:PD:normalized-law}.
If $d\ge3$, then $b_mb_{m'}\in\mathcal A$ by \eqref{eq:PD:scaled-coordinates}.
So $\mathcal A$ is closed under multiplication.
If $d\ge4$ the product is zero modulo $t\mathcal A$, as the corresponding product is in $C_B$.

Step 4 (products of total degree three).
Apart from products with the unit, these are the products $b_{x_j}b_m$ with $m\in\mathcal N$.
By Step 2, modulo $t\mathcal A$ such a product is $\sum_{m''\in\mathcal B_3}\gamma_{m''}(x_jm)(0)\,b_{m''}$.
We have to show that, for every cubic form $\mu$ with coefficients in $B$,
\begin{equation}\label{eq:PD:gamma-s}
\gamma_{m''}(\mu)(0)=s_{m''}(\mu)\qquad(m''\in\mathcal B_3),
\end{equation}
where $s_{m''}(\mu)$ is the image in $B$ of the coordinate of $\pi(\mu)$.
For a polynomial $f$ with coefficients in $B$, the constant terms $\gamma_m(f)(0)$ are the coordinates of the vector $(f(z_a))_a$ of the values at the given points in the basis of $B^n$ formed by the vectors $(m(z_a))_a$, $m\in\mathcal B$.
We use two facts about them.

Firstly, if $f$ has degree at most two, then $\gamma_{m''}(f)(0)=0$ for all $m''\in\mathcal B_3$.
It suffices to check this for monomials.
A monomial of degree at most two belongs to $\mathcal B$ or is a quadratic pivot $x_i^2$.
For the pivot, the incidence equation $G_i(z_a)=0$ gives $x_i^2(z_a)=\sum_{m\in\mathcal N}q_{i,m}m(z_a)-D_i(z_a)$, a combination of the values of elements of $\mathcal B$ of degree at most two.

Secondly, by \cref{app:PD:lem1} a cubic form $\mu$ over $B$ can be written as
\[
\mu=\sum_{i\in N_2}\sum_{j=1}^{e}\alpha_{ji}\,x_jQ_i+\sum_{o\in\mathcal O}\beta_o\,R_o+\sum_{m''\in\mathcal B_3}s_{m''}(\mu)\,m''
\]
with $\alpha_{ji},\beta_o\in B$.
At the given points $Q_i(z_a)=-D_i(z_a)$ and $R_o(z_a)=-D_o(z_a)$, by the incidence equations.
Hence the vector of the values of $\mu$ is the sum of $\sum_{m''}s_{m''}(\mu)\,(m''(z_a))_a$ and of the vector of the values of the polynomial $-\sum\alpha_{ji}x_jD_i-\sum\beta_oD_o$, which has degree at most two.
By the first fact the second vector has no coordinates at $\mathcal B_3$.
This proves \eqref{eq:PD:gamma-s}.

So $b_{x_j}b_m\equiv\sum_{m''}s_{m''}(x_jm)\,b_{m''}$ modulo $t\mathcal A$, in agreement with the third line of \eqref{eq:PD:normalized-law}.
The linear bijection of (iii) therefore respects the products of all pairs of basis elements, and it is an isomorphism of algebras.
\end{proof}

\begin{proposition}\label{app:PD:prop2}
Fix pivot data $(N_2,\mathcal O)$ for $(e,c,l)$.
Suppose that in every characteristic there is a witness, that is, for $p=0$ and for every prime number $p$ there are a field $K$ of characteristic $p$ and a witness over $K$.
Then the following hold.
\begin{enumerate}[label=(\roman*)]
\item The homomorphism $U\to P$ is injective and pure as an inclusion of abelian groups, and $U\otimes k\to P\otimes k$ is injective for every field $k$.
\item The normalized law $C_U$ has multiplication rate $n$ over $U$.
\item For every algebraically closed field $k$, every normalized law over $k$ is smoothable.
\end{enumerate}
\end{proposition}

\begin{proof}
(i) Let $\Sigma$ be a set of $n(c+l)$ of the variables.
The ring $P_\Sigma$ has the form \eqref{eq:PD:standard-etale} over the polynomial ring $R$ generated over $U$ by the variables of $\mathbf y$ outside $\Sigma$: the unknowns are the variables in $\Sigma$, the equations are the incidence equations, their number is that of the unknowns, and $J_\Sigma$ is the Jacobian determinant.
So $P_\Sigma$ is flat over $R$, and $R$ is free over $U$.
Hence $P_\Sigma$ is flat over $U$, and so is the finite product $P$.
A witness over a field $K$ of characteristic $p$ is a homomorphism from some $P_\Sigma$ to $K$.
So $P\otimes K\ne0$, which gives $P/pP\ne0$ if $p$ is a prime and $P\otimes\Q\ne0$ if $p=0$.
The ring $U$ is a domain of characteristic zero and every $U/pU$ is a domain.
\Cref{app:PD:lem8} gives (i).

(ii) Let $P_\Sigma\ne0$ and apply \cref{app:PD:lem9} to $B=P_\Sigma$ and the identity map.
Fix $m\ge3$ and let $T(t)$ be the multiplication tensor of order $m$ of $\mathcal A$ in the basis $(b_m)$, a tensor over $P_\Sigma[[t]]$.
Over $P_\Sigma((t))$ it is the multiplication tensor of the split algebra $P_\Sigma((t))^n$ in some basis, and has rank at most $n$.
Its value $T(0)$ is the multiplication tensor of $\mathcal A/t\mathcal A$, that is, of the normalized law over $P_\Sigma$.
By \cref{app:PD:lem6} this law has rate at most $n$ over $P_\Sigma$.
A tensor over a finite product of rings is a tuple of tensors over the factors.
Its rank is the largest of the ranks of its components, since decompositions over the factors can be extended by zero terms to a common length, and the same holds for its tensor powers.
So the normalized law over $P$ has rate at most $n$.
By (i) and \cref{src:2.5} the law $C_U$ has rate at most $n$ over $U$, and \eqref{eq:src:4.1} gives equality.

(iii) Let $k$ be algebraically closed.
The homomorphisms $y\colon U\to k$ are the points of an irreducible variety $\mathcal Y$, the open subset $\Delta\ne0$ of an affine space, and we write $C_y$ for the normalized law at $y$.
As in the proof of \cref{app:PD:prop1}(ii), the points $y$ for which $C_y$ is smoothable form a closed subset $\mathcal Y_{\mathrm{sm}}$.
Let $\mathcal Y_P$ be the set of the points $y$ that extend to a homomorphism $P\to k$, that is, to a configuration $P_\Sigma\to k$ for some $\Sigma$.
For such a point, \cref{app:PD:lem9} with $B=k$ gives an algebra $\mathcal A$ over $k[[t]]$, free with a basis that starts with the unit, such that $\mathcal A[t^{-1}]=k((t))^n$ and $\mathcal A/t\mathcal A\cong C_y$.
By \cref{app:PD:lem7} the law $C_y$ is smoothable.
So $\mathcal Y_P\subseteq\mathcal Y_{\mathrm{sm}}$, and it remains to show that $\mathcal Y_P$ is dense in $\mathcal Y$.
Let $f\in U\otimes k$ vanish on $\mathcal Y_P$.
Then the image of $f$ in $P\otimes k$ vanishes at every homomorphism $P\otimes k\to k$.
The $k$-algebra $P\otimes k$ is finitely generated, so by the Nullstellensatz the image of $f$ is nilpotent.
By (i) the map $U\otimes k\to P\otimes k$ is injective, so $f$ is nilpotent, and $f=0$ because $U\otimes k$ is a domain.
Hence $\mathcal Y_P$ is dense, and $\mathcal Y_{\mathrm{sm}}=\mathcal Y$.
\end{proof}

In the proof of (ii) no element of $U$ other than $\Delta$ is inverted in $U$ itself.
The Jacobian determinants and the determinant of the evaluation matrix are inverted in $P$ only, and purity returns the bound from $P$ to $U$.
By \cref{app:PD:prop1} the bound then passes to every structural law of the type in question.
So \cref{src:15.4} is reduced to the construction of witnesses.

\subsection{The first band}\label{sec:app:PD:first-band}

For the first band the number $c+l$ of affine relations is at most $e$.
A witness is then easy to find.
We let each affine relation involve one coordinate only, a different coordinate for each relation.
A relation of degree two in the coordinate $x_i$ with two distinct roots confines $x_i$ to two values, and a relation of degree three with three distinct roots confines it to three values.
The points lie on the product of these finite sets and of affine lines in the remaining coordinates, a set which we call a grid.
The next lemma shows that the monomials of the evaluation basis are independent functions on the grid.

\begin{lemma}\label{app:PD:lem10}
Let $k$ be an infinite field.
For each index $i\in\{1,\dots,e\}$ let $\Gamma_i\subseteq k$ be a set of two elements, or a set of three elements, or all of $k$, and put $\Gamma=\Gamma_1\times\dots\times\Gamma_e$.
\begin{enumerate}[label=(\roman*)]
\item Let $f$ be a polynomial over $k$ whose degree in $x_i$ is at most one whenever $\Gamma_i$ has two elements and at most two whenever $\Gamma_i$ has three elements.
If $f$ vanishes on $\Gamma$, then $f=0$.
\item Let $m_1,\dots,m_n$ be distinct monomials whose exponents satisfy the bounds of (i).
Then there are points $z_1,\dots,z_n\in\Gamma$ such that the matrix $(m_j(z_a))_{a,j}$ is invertible.
\end{enumerate}
\end{lemma}

\begin{proof}
(i) We use induction on $e$; for $e=0$ the assertion is trivial.
Write $f=\sum_jf_j(x_1,\dots,x_{e-1})\,x_e^j$ and fix a point $z'$ of $\Gamma_1\times\dots\times\Gamma_{e-1}$.
The polynomial $f(z',x_e)$ in one variable vanishes on $\Gamma_e$.
It has degree at most one and two roots, or degree at most two and three roots, or infinitely many roots.
So it is zero, and $f_j(z')=0$ for all $j$.
The polynomials $f_j$ satisfy the bounds on the degrees in $x_1,\dots,x_{e-1}$, so $f_j=0$ by induction.

(ii) Suppose that $z_1,\dots,z_s$ with $s<n$ have been chosen so that the $s$ rows $(m_j(z_a))_j$ are linearly independent.
Choose a nonzero vector $(\lambda_j)$ orthogonal to these rows.
By (i) the polynomial $\sum_j\lambda_jm_j$ does not vanish on $\Gamma$.
A point $z_{s+1}\in\Gamma$ at which it is not zero gives a row outside the span of the first $s$ rows.
After $n$ steps the matrix has rank $n$.
\end{proof}

\begin{theorem}\label{app:PD:band}
Let $0\le c\le e$ and $0\le l\le e-c$, and suppose that $g=M-l\ge1$.
\begin{enumerate}[label=(\roman*)]
\item Over every nonzero commutative ring, every structural law of type $(1,e,D_e-c,g)$ with onto quadratic product and independent consequences has optimal multiplication rate.
Its top corrections and the rank of its cubic map are arbitrary.
\item Every such law over a field is geometrically smoothable.
\end{enumerate}
\end{theorem}

This is part (i) of \cref{src:15.4}, together with part (iii) for the laws of part (i).
A local algebra over an algebraically closed field with radical Hilbert function $(1,e,D_e-c,g)$ and $\mathfrak m^4=0$ is such a law once complements of $\mathfrak m^2$ in $\mathfrak m$ and of $\mathfrak m^3$ in $\mathfrak m^2$ are chosen, with $L=\mathfrak m^3$, and its quadratic product is onto; so (ii) applies to it whenever its quadratic relations have independent consequences.
The same remark applies to \cref{app:PD:row,app:PD:triples} below.

\begin{proof}
We take the pivot data
\[
N_2=\{1,\dots,c\},\qquad\mathcal O=\{x_{c+1}^3,\dots,x_{c+l}^3\}.
\]
The omitted cubics have exponent zero at the indices of $N_2$, so they are admissible.
The evaluation basis $\mathcal B$ consists of the monomials of degree at most three whose exponent is at most one at every index $i\le c$ and at most two at every index $i$ with $c<i\le c+l$.
By \cref{app:PD:prop1,app:PD:prop2} it suffices to find a witness over an algebraically closed field $k$ of each characteristic.

Let $U\to k$ be the homomorphism that sends all variables $q_{i,m}$, $r_{o,m}$, $\tau_{i,m}$ to zero.
It sends $\Delta$ to $1$, and the leading forms become $Q_i=x_i^2$ for $i\le c$ and $R_o=x_i^3$ for $o=x_i^3$.
For $i\le c$ choose two distinct elements of $k$ and let $\Gamma_i$ be the set they form.
For $c<i\le c+l$ choose three distinct elements and let $\Gamma_i$ be their set; this is possible in every characteristic because $k$ is infinite.
For $i>c+l$ let $\Gamma_i=k$.
Let the lower terms be such that
\[
G_i=\prod_{\alpha\in\Gamma_i}(x_i-\alpha)\quad(i\le c),\qquad G_o=\prod_{\alpha\in\Gamma_i}(x_i-\alpha)\quad(o=x_i^3,\ c<i\le c+l).
\]
They have degree at most one and at most two, as required.
By \cref{app:PD:lem10}(ii), applied to the monomials of $\mathcal B$, there are points $z_1,\dots,z_n$ of the grid $\Gamma=\Gamma_1\times\dots\times\Gamma_e$ at which the evaluation matrix is invertible.
The incidence equations hold, because the affine relations vanish on $\Gamma$.
Consider the partial derivatives of the incidence equations with respect to the coordinates $z_{a,i}$ with $i\le c+l$.
The equation of the point $z_a$ and of the affine relation in the coordinate $x_i$ depends on $z_{a,i}$ only, and its derivative there is the derivative of $\prod_{\alpha\in\Gamma_i}(x_i-\alpha)$ at one of its roots, which is not zero because the roots are distinct.
So these partial derivatives form a diagonal matrix of size $n(c+l)$ with nonzero diagonal entries.
The Jacobian matrix of the incidence equations has rank $n(c+l)$, and we have a witness.
\end{proof}

For $c=0$ the theorem covers the full-square types $(1,e,D_e,g)$ with $C_e-e\le g\le C_e$, with which the upper interval of \cref{src:15.5} begins.
In this case there are no top corrections to be produced, the configuration does not depend on $t$, and the degeneration of \cref{app:PD:lem9} is the one described in \cref{loc:S08:upper}.

\Cref{app:PD:band} allows any rank of the cubic map, but the rank $g$ of the top layer is at most $M$.
For $c=0$ the proof also gives the case in which the top layer has more than $C_e$ directions.
A structural law of type $(1,e,D_e,g)$ with $g>C_e$ has a top layer that cannot be spanned by the products of three generators, since there are only $C_e$ cubic monomials.
We call the additional directions redundant.

\begin{proposition}\label{app:PD:prop3}
Let $g>C_e$.
Over every nonzero commutative ring, every structural law of type $(1,e,D_e,g)$ with onto quadratic product has optimal multiplication rate, whatever the rank of its cubic map.
Every such law over a field is geometrically smoothable.
\end{proposition}

\begin{proof}
Here $c=0$, the quadratic product of such a law is an isomorphism, and the length is $n=1+e+D_e+g$.

Step 1 (the universal law).
Let $U^{\Phi}$ be the polynomial ring over $\Z$ in variables $\phi_{s,\mu}$, for $1\le s\le g$ and all cubic monomials $\mu$, and let $\Phi\colon U^{\Phi}[x]_3\to(U^{\Phi})^g$ be the linear map with $\Phi_s(\mu)=\phi_{s,\mu}$.
Let $C^{\Phi}$ be the law of the chart with $\Pi_2$ and $\Pi_3$ empty in \cref{sec:app:PD:charts}: its basis consists of $1$, the $x_j$, elements $w_m$ for all quadratic monomials $m$, and $\ell_1,\dots,\ell_g$, and its products are $x_j\cdot x_k=w_{x_jx_k}$ and $x_j\cdot w_m=\sum_s\Phi_s(x_jm)\ell_s$.
The proof of \cref{app:PD:lem3} for $c=0$ chooses no minors and does not use that the ring is local.
It shows that every structural law of type $(1,e,D_e,g)$ with onto quadratic product over a ring $A$ is a base change of $C^{\Phi}$.
So it suffices to prove that $C^{\Phi}$ has rate at most $n$ over $U^{\Phi}$; the lower bound is \eqref{eq:src:4.1}.

Step 2 (a pure localization).
Let $\delta'$ be the determinant of the square matrix of size $C_e$ with entries $\phi_{s,\mu}$, $1\le s\le C_e$.
It is a determinant of independent variables, so it is not zero modulo any prime, and $U^{\Phi}\subseteq B=U^{\Phi}[\delta'^{-1}]$ is pure as an inclusion of abelian groups by \cref{src:14.8:lem1}.
Over $B$ the elements $\Phi(\mu)$, for the $C_e$ cubic monomials $\mu$, together with $\ell_s$ for $s>C_e$ are a basis of the top layer, since the determinant of their coordinates is $\delta'$.
Let $L_0$ be the span of the $\Phi(\mu)$ and write $z_1,\dots,z_{g-C_e}$ for the elements $\ell_s$ with $s>C_e$.
Then $C_0=B1\oplus V\oplus W\oplus L_0$ is a subalgebra of $C^{\Phi}\otimes B$, and $C^{\Phi}\otimes B=C_0\oplus\bigoplus_iBz_i$.
In $C_0$ the products of two and of three generators are a basis of $W$ and of $L_0$, and all products of four generators vanish.
So $C_0$ is the quotient of $B[x_1,\dots,x_e]$ by the monomials of degree four, which is the normalized law for $c=0$ and $l=0$.
By \cref{app:PD:band} it has rate $n_0=1+e+D_e+C_e$ over every ring.
The elements $z_i$ annihilate $V\oplus W\oplus L$.

Step 3 (splitting off the redundant directions).
Over $B[t]$ change the products of the $z_i$ to
\[
z_i\cdot z_i=t\,z_i,\qquad z_i\cdot z_j=0\quad(i\ne j),
\]
and keep all other products.
The radical part of the new law is the direct product of the nonunital algebra $V\oplus W\oplus L_0$ and of the nonunital algebras $B[t]z_i$, each of which is commutative and associative, so the new law is commutative and associative.
At $t=0$ it is $C^{\Phi}\otimes B$.
Over $B[t,t^{-1}]$ the elements $\epsilon_i=z_i/t$ satisfy $\epsilon_i^2=\epsilon_i$, $\epsilon_i\epsilon_j=0$ for $i\ne j$, and they annihilate $V\oplus W\oplus L_0$.
So they are orthogonal idempotents, each generating an ideal that is free of rank one, and the complementary idempotent $1-\sum_i\epsilon_i$ gives a factor isomorphic to $C_0\otimes B[t,t^{-1}]$.
The multiplication tensor of the product is the direct sum of the multiplication tensors of the factors, and asymptotic rank is subadditive under direct sums, as shown in the proof of \cref{src:14.9:thm1}.
So the rate of the deformed law over $B[t,t^{-1}]$ is at most $n_0+(g-C_e)=n$.
\Cref{src:14.9:lem1} gives rate at most $n$ for $C^{\Phi}\otimes B$ over $B$, and \cref{src:2.5} gives it for $C^{\Phi}$ over $U^{\Phi}$.

Step 4 (smoothability).
Let $k$ be an algebraically closed field.
The laws $C^{\Phi}$ over $k$ are the points of an affine space, and the smoothable ones form a closed subset.
It suffices to show that the laws with $\delta'\ne0$ are smoothable, since they are dense.
Such a law is the fiber at $t=0$ of the family of Step 3 over $k[t]$, whose fibers at $t\ne0$ are isomorphic to $C_0\times k^{g-C_e}$ with $C_0=k[x]/(x_1,\dots,x_e)^4$.
The algebra $C_0$ is smoothable by \cref{app:PD:band}.
Consider the map that sends a law $\lambda$ of rank $n_0$, with basis $e_0=1,e_1,\dots,e_{n_0-1}$, to the law of the product of $\lambda$ and $k^{g-C_e}$ in the basis formed by the unit, the elements $(e_i,0)$ with $i\ge1$, and the idempotents of $k^{g-C_e}$.
Its structure constants are polynomials in those of $\lambda$, so it is a regular map from $\mathcal H_{n_0}(k)$ to $\mathcal H_n(k)$.
It sends split laws to split laws, hence their closure into the closure of the split laws.
So $C_0\times k^{g-C_e}$ is smoothable, the fibers at $t\ne0$ are smoothable, and so is the fiber at $t=0$, because the smoothable laws are closed.
\end{proof}

\subsection{The further row}\label{sec:app:PD:row}

In the further row the top layer has rank $g=M-(r+1)$ with $r=e-c$.
A law of this type has $l=r+1$ cubic relations beyond the consequences of its $c$ quadratic relations, so there are $c+l=e+1$ affine relations, one more than the number of coordinates.
The points can no longer be taken freely on a grid.
We keep $e$ affine relations in single coordinates, which confine the points to a finite grid, and we have to choose $n$ points of the grid that lie on one further cubic hypersurface.
We also have to show that the Jacobian matrix of \cref{app:PD:def2} has full rank at this configuration.
The points alone do not have enough freedom for this, and the lower terms of the relations must be varied.

\begin{theorem}\label{app:PD:row}
Let $0\le c\le e$, let $r=e-c$, and suppose that $g=M-(r+1)>0$.
Assume that either $c\le3$ and $r\ge4$, or $c\ge4$, $r\ge7$ and
\begin{equation}\label{eq:PD:capacity}
\binom{c}{3}\le2\left(\binom{r-1}{3}-(r-3)-1\right)+(c-1)\left(\binom{r-1}{2}-1\right).
\end{equation}
\begin{enumerate}[label=(\roman*)]
\item Over every nonzero commutative ring, every structural law of type $(1,e,D_e-c,g)$ with onto quadratic product and independent consequences has optimal multiplication rate.
Its top corrections and the rank of its cubic map are arbitrary.
\item Every such law over a field is geometrically smoothable.
\end{enumerate}
\end{theorem}

This is part (ii) of \cref{src:15.4}, together with part (iii) for the laws of part (ii).
The inequality \eqref{eq:PD:capacity} holds whenever $c\ge4$, $r\ge7$ and $3c\le2e-3$; this is shown in \cref{app:PD:rem1}.
The proof of the theorem occupies the rest of this subsection and is completed after \cref{app:PD:prop7}.

Throughout the subsection $k$ is an algebraically closed field of arbitrary characteristic, and $r\ge4$.
We number the coordinates so that
\[
N_3=\{1,\dots,r\},\qquad N_2=\{r+1,\dots,e\}.
\]
The indices in $N_3$ are called ternary and those in $N_2$ binary, and we put $b_i=1$ for ternary $i$ and $b_i=0$ for binary $i$.
The pivot data are $N_2$ and
\[
\mathcal O=\{x_i^3:i\in N_3\}\cup\{x_1x_2x_3\}.
\]
So $l=r+1$.
A monomial is called reduced if its exponent is at most one at every binary index and at most two at every ternary index.
The evaluation basis $\mathcal B$ consists of the reduced monomials of degree at most three other than $x_1x_2x_3$.

We fix an element $a\in k$ different from $0$, $1$ and $-1$, and the coordinate polynomials
\[
f_i=x_i(x_i-1)\quad(i\in N_2),\qquad f_i=x_i(x_i-1)(x_i-a)\quad(i\in N_3).
\]
Their derivatives at their roots are
\begin{equation}\label{eq:PD:fprime}
f_i'(0)=-1,\quad f_i'(1)=1\quad(i\in N_2),\qquad f_i'(0)=a,\quad f_i'(1)=1-a,\quad f_i'(a)=a(a-1)\quad(i\in N_3),
\end{equation}
and they are not zero in any characteristic.
The points will lie on the grid of the common zeros of the $f_i$, so a binary coordinate takes the values $0,1$ and a ternary coordinate the values $0,1,a$.

Several steps below hold only when $a$ avoids finitely many values.
We say that a statement holds for general $a$ if it holds for all $a\in k$ outside a finite set.
The excluded values will be the zeros and poles of finitely many rational functions of $a$ with integer coefficients.
For each such function we have to make sure that it is not zero as an element of the field $k(a)$ of rational functions, whatever the characteristic of $k$.
Since $k$ is infinite, general elements $a$ exist.

\subsubsection*{Nodes and the additional cubic}

We call the points of the configuration nodes.
Let $\mathbf e_1,\dots,\mathbf e_e$ be the standard basis vectors of $k^e$, and call the set of the indices of the nonzero coordinates of a node its support.
By a pair and a triple we mean a set of two and of three indices.
For a set $S$ of indices we write $x_S=\prod_{i\in S}x_i$.

\begin{definition}\label{app:PD:def3}
A node configuration consists of the following points of the grid and of a scalar $\kappa\in k$.
\begin{enumerate}[label=(\alph*)]
\item The low nodes: the origin; the nodes $\mathbf e_i$ for all indices $i$; for every pair $\{i,j\}$ the node $\mathbf e_i+\mathbf e_j$; and for every pair $\{i,j\}$ and every ternary member $i$ of it the node $a\mathbf e_i+\mathbf e_j$.
\item The triple nodes: for every triple $S$ that contains a ternary index, a nonempty set $\mathcal D(S)\subseteq S\cap N_3$ is given, and the nodes are
\[
\nu(S,d)=a\,\mathbf e_d+\sum_{i\in S\setminus\{d\}}\mathbf e_i\qquad(d\in\mathcal D(S)).
\]
We call $d$ the distinguished index of $\nu(S,d)$.
\item The lifted nodes: for every triple $J$ of binary indices one node
\[
\lambda(J)=\sum_{b\in J}\mathbf e_b+\theta(J),
\]
where $\theta(J)$ is a nonzero vector supported on $N_3$ with coordinates in $\{0,1,a\}$.
\end{enumerate}
The additional cubic of the configuration is
\begin{equation}\label{eq:PD:H}
\begin{aligned}
H={}&\sum_{i}b_i\,(x_i^2-x_i)+\sum_{i<j}\bigl[(b_i+b_j)\,x_ix_j-b_i\,x_i^2x_j-b_j\,x_ix_j^2\bigr]\\
&+(a-1)\sum_{S\cap N_3\ne\emptyset}x_S+\kappa\sum_{J\subseteq N_2}x_J,
\end{aligned}
\end{equation}
where $S$ and $J$ run over the triples of indices.
We require two conditions.
\begin{enumerate}[label=(N\arabic*)]
\item Join two ternary indices by an edge when they both belong to $\mathcal D(S)$ for some $S$.
The resulting graph on $N_3$ is connected, and $\sum_S(\abs{\mathcal D(S)}-1)=r-1$.
\item $H(\lambda(J))=0$ for every triple $J$ of binary indices.
\end{enumerate}
The low nodes are also called the nodes of support at most two, and the triple nodes and lifted nodes are called the high nodes.
\end{definition}

A triple of binary indices carries no triple node, because a triple node needs a ternary distinguished index.
The lifted node takes its place.
It has the three binary coordinates of $J$ equal to one, and in addition some nonzero ternary coordinates, so its support has more than three elements.
When $c\le2$ there are no lifted nodes, and $\kappa$ does not occur.

We shall use three configurations.
\begin{enumerate}[label=(\Roman*)]
\item For $c\le2$: $\mathcal D(\{1,2,j\})=\{1,j\}$ for $4\le j\le r$, $\mathcal D(\{1,2,3\})=\{1,2,3\}$, and for every other triple $S$ that contains a ternary index, $\mathcal D(S)$ consists of one element of $S\cap N_3$, chosen arbitrarily.
\item For $c=3$: the sets $\mathcal D(S)$ are as in (I), the single lifted node is $\lambda(N_2)=\sum_{b\in N_2}\mathbf e_b+a\,\mathbf e_\tau$ for a fixed ternary index $\tau$, and $\kappa=-a(a-1)$.
\item For $c\ge4$ and $r\ge7$: $\mathcal D(\{2,3,j\})=\{2,j\}$ for $j=1$ and for $5\le j\le r$, $\mathcal D(\{2,3,4\})=\{2,3,4\}$, and $\mathcal D(S)$ consists of the smallest element of $S\cap N_3$ for every other triple $S$ that contains a ternary index.
The lifted nodes have support of size six and are specified in \cref{app:PD:def4} below, and $\kappa=-(a-1)(6a+9)$.
\end{enumerate}
In (I) and (II) the graph of (N1) has the edges $\{1,j\}$ for $j\ge2$ and the edge $\{2,3\}$, and $\sum_S(\abs{\mathcal D(S)}-1)=(r-3)+2$.
In (III) it has the edges $\{2,j\}$ for $j\ne2$ and the edge $\{3,4\}$, and the sum is $(r-3)+2$ again.
So (N1) holds in the three cases.
Condition (N2) is checked in \cref{app:PD:lem11}.

Next we count the nodes.
There are $1+e$ nodes of support at most one, $\binom e2$ nodes $\mathbf e_i+\mathbf e_j$, and $r(e-1)$ nodes $a\mathbf e_i+\mathbf e_j$, one for each ternary $i$ and each $j\ne i$.
By (N1) there are $\binom e3-\binom c3+r-1$ triple nodes, and there are $\binom c3$ lifted nodes.
Since $C_e=\binom e3+e^2$ and $D_e=\binom e2+e$, the total is
\[
1+e+\binom e2+r(e-1)+\binom e3+r-1=1+e+(D_e-c)+(C_e-ce-r-1)=n .
\]
The nodes are distinct: nodes with the same support differ in the position of the coordinate equal to $a$, and the lifted nodes of different triples $J$ have different supports.

The next lemma gives the values of $H$ and of its partial derivatives at the points of the grid.
All later computations of this subsection are read off from it.

\begin{lemma}\label{app:PD:lem11}
Let $\nu$ be a point of the grid.
\begin{enumerate}[label=(\roman*)]
\item Suppose that $\nu$ has $p$ coordinates equal to $a$ and $u$ coordinates equal to $1$, of which $u_2$ are binary.
Then
\[
H(\nu)=p\,a(a-1)\bigl(1-(p-1)a-u\bigr)+(a-1)\Bigl[\tbinom p3a^3+\tbinom p2u\,a^2+p\tbinom u2a+\tbinom u3-\tbinom{u_2}3\Bigr]+\kappa\tbinom{u_2}3 .
\]
\item Let $i$ be an index, let $x=\nu_i$, and suppose that among the other coordinates of $\nu$ there are $p'$ equal to $a$ and $u'$ equal to $1$, of which $u_2'$ are binary.
If $i$ is ternary, then
\[
\partial_iH(\nu)=(2x-1)(1-p'a-u')-p'a(a-1)+(a-1)\Bigl[\tbinom{p'}2a^2+p'u'a+\tbinom{u'}2\Bigr].
\]
If $i$ is binary, then
\[
\partial_iH(\nu)=-p'a(a-1)+(a-1)\Bigl[\tbinom{p'}2a^2+p'u'a+\tbinom{u'}2-\tbinom{u_2'}2\Bigr]+\kappa\tbinom{u_2'}2 .
\]
\item $H$ vanishes at all low nodes and at all triple nodes, for every $\kappa$.
\item At a point with three binary coordinates equal to $1$, one ternary coordinate equal to $a$, $u_3$ ternary coordinates equal to $1$ and all other coordinates zero,
\[
H=(a-1)\Bigl[-(2+u_3)\,a+\tbinom{3+u_3}{2}\,a+\tbinom{3+u_3}{3}-1\Bigr]+\kappa .
\]
For $u_3=0$ this is $a(a-1)+\kappa$, and for $u_3=2$ it is $(a-1)(6a+9)+\kappa$.
So (N2) holds for the configurations (II) and (III), whose lifted nodes are of this form with $u_3=0$ and with $u_3=2$.
\end{enumerate}
\end{lemma}

\begin{proof}
The first two sums in \eqref{eq:PD:H} can be written as
\begin{equation}\label{eq:PD:H-first-part}
\sum_ib_i\,x_i(x_i-1)\Bigl(1-\sum_{j\ne i}x_j\Bigr),
\end{equation}
as one sees by expanding the product.
The last two sums are $(a-1)$ times the elementary symmetric polynomial of degree three in all coordinates, plus $(\kappa-(a-1))$ times the elementary symmetric polynomial of degree three in the binary coordinates.

(i) The factor $x_i(x_i-1)$ is zero at a coordinate equal to $0$ or $1$ and equals $a(a-1)$ at a coordinate equal to $a$; such a coordinate is ternary, so $b_i=1$.
For such $i$ the sum of the other coordinates is $(p-1)a+u$.
This gives the first term.
The elementary symmetric polynomial of degree three of $p$ values $a$ and $u$ values $1$ is $\binom p3a^3+\binom p2ua^2+p\binom u2a+\binom u3$, and that of the binary coordinates is $\binom{u_2}3$.

(ii) Let $i$ be ternary.
The derivative of \eqref{eq:PD:H-first-part} with respect to $x_i$ is $(2x_i-1)(1-\sum_{j\ne i}x_j)-\sum_{j\ne i}b_jx_j(x_j-1)$, and the derivative of the elementary symmetric polynomial of degree three is the elementary symmetric polynomial of degree two in the other coordinates.
Every triple that contains $i$ contains a ternary index, so the binary triples do not contribute.
For binary $i$ the first term of the derivative of \eqref{eq:PD:H-first-part} is absent because $b_i=0$, and the pairs of binary coordinates other than $i$ occur with the coefficient $\kappa$ in place of $a-1$.

(iii) A low node or a triple node has $u_2\le2$, so $\kappa$ does not occur in (i).
For $p=0$ and $u\le2$ all terms of (i) vanish.
For $p=1$ the formula reads $a(a-1)(1-u)+(a-1)\binom u2a$, which is zero for $u=1$ and for $u=2$.

(iv) Here $p=1$, $u=3+u_3$ and $u_2=3$, and (i) gives $a(a-1)(-2-u_3)+(a-1)[\binom{3+u_3}2a+\binom{3+u_3}3-1]+\kappa$.
For $u_3=0$ we get $-2a(a-1)+3a(a-1)+\kappa$, and for $u_3=2$ we get $-4a(a-1)+(a-1)(10a+9)+\kappa$.
With the values of $\kappa$ in (II) and (III) both expressions vanish.
\end{proof}

\begin{proposition}\label{app:PD:prop4}
Consider a node configuration.
\begin{enumerate}[label=(\roman*)]
\item A polynomial of degree at most three over $k$ vanishes at all nodes if and only if it is a linear combination of the polynomials $f_i$ with $i\in N_3$, the polynomials $f_i$ and $x_jf_i$ with $i\in N_2$ and $1\le j\le e$, and $H$.
\item These $r+c(e+1)+1$ polynomials together with the monomials of $\mathcal B$ are a basis of $k[x]_{\le3}$.
\item The evaluation matrix of $\mathcal B$ at the $n$ nodes is invertible.
\end{enumerate}
\end{proposition}

\begin{proof}
(ii) The monomials of degree at most three outside $\mathcal B$ are $x_i^3$ for $i\in N_3$, the monomials $x_i^2$ and $x_jx_i^2$ for $i\in N_2$, and $x_1x_2x_3$.
Their number is $r+c(e+1)+1$.
The polynomial $f_i$ with $i\in N_3$ contains $x_i^3$ with coefficient one and otherwise monomials of $\mathcal B$.
For $i\in N_2$ the polynomial $f_i=x_i^2-x_i$ contains $x_i^2$, and $x_jf_i=x_jx_i^2-x_jx_i$ contains $x_jx_i^2$; the second monomial of $x_jf_i$ belongs to $\mathcal B$ if $j\ne i$ and is $x_i^2$ if $j=i$.
The monomials of $H$ are $x_i^2$ and $x_i$ with $i$ ternary, products $x_ix_j$, monomials $x_i^2x_j$ with $i$ ternary, and squarefree cubic monomials.
All of them belong to $\mathcal B$ except $x_1x_2x_3$, which has the coefficient $a-1\ne0$.
So, in a suitable order, the coefficients of the listed polynomials at the monomials outside $\mathcal B$ form a triangular matrix with nonzero diagonal entries.
This proves (ii).

(i) The polynomials $f_i$ vanish on the grid, and $H$ vanishes at the nodes by \cref{app:PD:lem11}(iii) and (N2).
Conversely let $F$ be a polynomial of degree at most three that vanishes at all nodes.
Subtracting a combination of the $f_i$ and of the $x_jf_i$ with $i\in N_2$, we may assume that all monomials of $F$ are reduced.
Write
\[
F=F_0+\sum_i(\alpha_ix_i+u_ix_i^2)+\sum_{i<j}\bigl(\gamma_{ij}x_ix_j+\gamma'_{ij}x_i^2x_j+\gamma''_{ij}x_ix_j^2\bigr)+\sum_S\theta_Sx_S ,
\]
where $S$ runs over the triples, and where $u_i=0$ for binary $i$, $\gamma'_{ij}=0$ for binary $i$ and $\gamma''_{ij}=0$ for binary $j$.

The value at the origin is $F_0=0$.
The value at $\mathbf e_i$ is $\alpha_i+u_i=0$.
So the terms in one variable are $\sum_iu_i(x_i^2-x_i)$, and they vanish at all points with coordinates $0$ and $1$.
The value at $\mathbf e_i+\mathbf e_j$ is therefore $\gamma_{ij}+\gamma'_{ij}+\gamma''_{ij}=0$.
If $i$ is ternary, the value at $a\mathbf e_i+\mathbf e_j$ is
\[
u_i(a^2-a)+a\gamma_{ij}+a^2\gamma'_{ij}+a\gamma''_{ij}=a(a-1)(u_i+\gamma'_{ij}),
\]
so $\gamma'_{ij}=-u_i$; this also holds for binary $i$, where both sides are zero.
In the same way $\gamma''_{ij}=-u_j$, and then $\gamma_{ij}=u_i+u_j$.
So the terms of $F$ in one and two variables are those of \eqref{eq:PD:H}, with $u_i$ in place of $b_i$.

Let $\nu(S,d)$ be a triple node, with $S=\{d,i,i'\}$.
The terms in one variable contribute $u_d(a^2-a)$.
The terms of the pair $\{d,i\}$ contribute $(u_d+u_i)a-u_da^2-u_ia=-u_d(a^2-a)$, and so do those of $\{d,i'\}$, while those of $\{i,i'\}$ contribute zero.
The term of $S$ contributes $a\theta_S$.
Hence $\theta_S=(a-1)u_d$ for every $d\in\mathcal D(S)$.
In particular $u_d=u_{d'}$ when $d$ and $d'$ are joined by an edge of the graph of (N1).
The graph is connected, so all $u_i$ with $i$ ternary are equal to one element $u$, and $\theta_S=(a-1)u$ for all triples $S$ that contain a ternary index.
Thus $F-uH$ is a combination $\sum_J\theta'_Jx_J$ of monomials of triples of binary indices.
At the lifted node $\lambda(J)$ the only such monomial that does not vanish is $x_J$, with value one, and $F$ and $H$ vanish there.
So $\theta'_J=0$ for all $J$, and $F=uH$.

(iii) By (i) and (ii), a combination of the monomials of $\mathcal B$ that vanishes at all nodes is zero.
The evaluation matrix is square of size $n$, so it is invertible.
\end{proof}

In terms of \cref{sec:app:PD:incidence} the configuration is the following.
The homomorphism $U\to k$ sends all $q_{i,m}$ and $\tau_{i,m}$ to zero, so that $Q_i=x_i^2$ for $i\in N_2$, and $\Delta$ to $1$.
The affine relations are
\begin{equation}\label{eq:PD:grid-relations}
G_i=f_i\quad(i\in N_2),\qquad G_o=f_i\quad(o=x_i^3,\ i\in N_3),\qquad G_o=\frac{H}{a-1}\quad(o=x_1x_2x_3).
\end{equation}
The last relation has the required form.
Indeed, the cubic monomials of $H$ are selected cubics, with the exception of $x_1x_2x_3$, and its other monomials have degree at most two.
This determines the images of the $r_{o,m}$ and the lower terms.
The points are the $n$ nodes.
The incidence equations hold and the evaluation matrix is invertible, by \cref{app:PD:prop4}.
What remains is the condition on the Jacobian matrix.

\subsubsection*{The differential}

The incidence equations are $f_i(\nu)=0$ and $H(\nu)=0$ for all nodes $\nu$, in total $n(e+1)$ equations.
We vary the nodes and the lower terms of the $e+1$ relations.
The lower term of a binary $f_i$ has degree at most one, and the lower terms of a ternary $f_i$ and of $H$ have degree at most two.
For a node $\nu$ and an index $i$ put
\[
\rho_i(\nu)=\frac{\partial_iH(\nu)}{f_i'(\nu_i)} .
\]
We call these numbers the ratios of the configuration.

\begin{lemma}\label{app:PD:lem12}
Let $\mathfrak F$ be the space of the functions on the set of nodes of the form
\[
\nu\longmapsto q_H(\nu)+\sum_{i=1}^{e}\rho_i(\nu)\,q_i(\nu),
\]
where $q_H$ and the $q_i$ with $i\in N_3$ are polynomials of degree at most two and the $q_i$ with $i\in N_2$ are polynomials of degree at most one.
The Jacobian matrix of the incidence equations at the configuration \eqref{eq:PD:grid-relations}, with respect to the coordinates of the nodes and the coefficients of the lower terms, has rank $n(e+1)$ if and only if $\mathfrak F$ is the space of all functions on the set of nodes.
\end{lemma}

\begin{proof}
Let $\delta\nu\in k^e$ be the variation of the node $\nu$, let $q_i$ be the variation of the lower term of $f_i$, and let $q_H$ be the variation of the lower term of $H$; the scalar factor $a-1$ in \eqref{eq:PD:grid-relations} plays no role.
The polynomial $f_i$ involves the coordinate $x_i$ only.
So the differentials of the incidence equations are
\[
f_i'(\nu_i)\,\delta\nu_i+q_i(\nu)\quad(1\le i\le e),\qquad\sum_{i=1}^{e}\partial_iH(\nu)\,\delta\nu_i+q_H(\nu),
\]
for every node $\nu$.
The Jacobian matrix has rank $n(e+1)$ if and only if these linear forms in the variations take all systems of values $(\sigma_{i,\nu})$, $(\sigma_{H,\nu})$.
Since $f_i'(\nu_i)\ne0$, the first equations are solved by $\delta\nu_i=(\sigma_{i,\nu}-q_i(\nu))/f_i'(\nu_i)$, whatever the $q_i$ are.
Substituting, the last equations become
\[
q_H(\nu)-\sum_i\rho_i(\nu)\,q_i(\nu)=\sigma_{H,\nu}-\sum_i\rho_i(\nu)\,\sigma_{i,\nu}\qquad\text{for all nodes }\nu .
\]
The right side is an arbitrary function on the set of nodes, and the left side runs through $\mathfrak F$, since the signs of the $q_i$ are immaterial.
\end{proof}

The values of the ratios follow from \cref{app:PD:lem11}(ii) and \eqref{eq:PD:fprime}.
We list those that are needed.
In the tables a coordinate of a node is called active if it is not zero.

\begin{lemma}\label{app:PD:lem13}
\begin{enumerate}[label=(\roman*)]
\item Let $i$ be a ternary index.
At the nodes of support at most one every product $x_jx_k$ of two coordinates vanishes, and at the nodes of support two and three the ratio $\rho_i$ has the following values.
\begin{center}
\begin{tabular}{@{}lll@{}}
\toprule
node & coordinate $i$ & $\rho_i$\\
\midrule
pair node $\mathbf e_j+\mathbf e_k$ or $a\mathbf e_j+\mathbf e_k$ & $0$ & $1$\\
pair node $\mathbf e_i+\mathbf e_j$ or $a\mathbf e_i+\mathbf e_j$ & $1$ or $a$ & $0$\\
pair node $\mathbf e_i+a\mathbf e_j$ & $1$ & $1+a$\\
triple node & $0$ & $a+1$\\
triple node & $a$ & $-1/(a-1)$\\
triple node & $1$ & $a/(a-1)$\\
\bottomrule
\end{tabular}
\end{center}
\item Let $b$ be a binary index.
Then $\rho_b$ is zero at the origin and at the nodes $\mathbf e_j$ with $j\ne b$, and at the pair nodes that have a ternary active coordinate it has the following values.
\begin{center}
\begin{tabular}{@{}lll@{}}
\toprule
node & coordinate $b$ & $\rho_b$\\
\midrule
$\mathbf e_b+\mathbf e_j$ & $1$ & $0$\\
$\mathbf e_b+a\mathbf e_j$ & $1$ & $a(1-a)$\\
$\mathbf e_j+\mathbf e_k$ & $0$ & $1-a$\\
$a\mathbf e_j+\mathbf e_k$ & $0$ & $0$\\
\bottomrule
\end{tabular}
\end{center}
\item Let $i$ be a ternary index and let $\lambda(J)$ be a lifted node that has, besides its three binary coordinates equal to $1$, one ternary coordinate equal to $a$ and $u_3$ ternary coordinates equal to $1$.
If $u_3=0$, then
\[
\rho_i(\lambda(J))=2a+2-\frac1a\quad\text{if }\lambda(J)_i=0,\qquad
\rho_i(\lambda(J))=-\frac{a+1}{a(a-1)}\quad\text{if }\lambda(J)_i=a .
\]
If $u_3=2$, then
\[
\rho_i(\lambda(J))=
\begin{cases}
4a+7-\dfrac6a&\text{if }\lambda(J)_i=0,\\[2mm]
\dfrac{2(a-3)}{a(a-1)}&\text{if }\lambda(J)_i=a,\\[2mm]
\dfrac{3a^2+2a-9}{1-a}&\text{if }\lambda(J)_i=1 .
\end{cases}
\]
\end{enumerate}
\end{lemma}

\begin{proof}
(i) We apply the first formula of \cref{app:PD:lem11}(ii), with $(x;p',u')$ as follows.
At a pair node with $\nu_i=0$ we have $(0;0,2)$ or $(0;1,1)$, and $\partial_iH=1+(a-1)=a$ or $\partial_iH=a-a(a-1)+(a-1)a=a$; dividing by $f_i'(0)=a$ gives $1$.
At $\mathbf e_i+\mathbf e_j$ and at $a\mathbf e_i+\mathbf e_j$ we have $(1;0,1)$ and $(a;0,1)$, and the factor $1-p'a-u'$ vanishes, so $\partial_iH=0$.
At $\mathbf e_i+a\mathbf e_j$ we have $(1;1,0)$ and $\partial_iH=(1-a)-a(a-1)=(1-a)(1+a)$; dividing by $f_i'(1)=1-a$ gives $1+a$.
At a triple node with $\nu_i=0$ we have $(0;1,2)$ and
\[
\partial_iH=(a+1)-a(a-1)+(a-1)(2a+1)=a(a+1).
\]
With $\nu_i=a$ we have $(a;0,2)$ and $\partial_iH=-(2a-1)+(a-1)=-a$; dividing by $f_i'(a)=a(a-1)$ gives $-1/(a-1)$.
With $\nu_i=1$ we have $(1;1,1)$ and $\partial_iH=-a-a(a-1)+(a-1)a=-a$; dividing by $1-a$ gives $a/(a-1)$.

(ii) We apply the second formula of \cref{app:PD:lem11}(ii).
In all the cases listed $u_2'\le1$, so $\kappa$ does not occur.
At the origin and at $\mathbf e_j$ we have $p'=0$ and $u'\le1$, and $\partial_bH=0$.
At $\mathbf e_b+\mathbf e_j$ we have $(p',u')=(0,1)$ and $\partial_bH=0$.
At $\mathbf e_b+a\mathbf e_j$ we have $(1,0)$ and $\partial_bH=-a(a-1)$, and $f_b'(1)=1$.
At $\mathbf e_j+\mathbf e_k$, where one of $j,k$ is ternary, we have $(0,2)$ and $u_2'\le1$, so $\partial_bH=a-1$, and $f_b'(0)=-1$.
At $a\mathbf e_j+\mathbf e_k$ we have $(1,1)$ and $\partial_bH=-a(a-1)+(a-1)a=0$.

(iii) We apply the first formula of \cref{app:PD:lem11}(ii) again.
Let $u_3=0$.
For $\lambda(J)_i=0$ we have $(0;1,3)$ and
\[
\partial_iH=(a+2)-a(a-1)+(a-1)(3a+3)=2a^2+2a-1,
\]
which is divided by $a$.
For $\lambda(J)_i=a$ we have $(a;0,3)$ and $\partial_iH=-2(2a-1)+3(a-1)=-a-1$, which is divided by $a(a-1)$.
Let $u_3=2$.
For $\lambda(J)_i=0$ we have $(0;1,5)$ and
\[
\partial_iH=(a+4)-a(a-1)+(a-1)(5a+10)=4a^2+7a-6 .
\]
For $\lambda(J)_i=a$ we have $(a;0,5)$ and $\partial_iH=-4(2a-1)+10(a-1)=2a-6$.
For $\lambda(J)_i=1$ we have $(1;1,4)$ and
\[
\partial_iH=-(a+3)-a(a-1)+(a-1)(4a+6)=3a^2+2a-9 .
\]
These are divided by $a$, $a(a-1)$ and $1-a$.
\end{proof}

The first step towards $\mathfrak F$ being everything concerns the nodes of support at most two.

\begin{lemma}\label{app:PD:lem14}
For general $a$, every function on the set of low nodes is the restriction of a function in $\mathfrak F$.
\end{lemma}

\begin{proof}
Let $\omega$ be a function on the set of low nodes such that $\sum_\nu\omega(\nu)F(\nu)=0$ for all $F\in\mathfrak F$, the sum being over the low nodes.
We show that $\omega=0$.

(a) Let $\{j,k\}$ be a pair of ternary indices.
The functions $x_jx_k$, $\rho_jx_jx_k$ and $\rho_kx_jx_k$ belong to $\mathfrak F$: take $q_H=x_jx_k$, or $q_j=x_jx_k$, or $q_k=x_jx_k$, and all other polynomials zero.
Among the low nodes they vanish outside the three nodes $\mathbf e_j+\mathbf e_k$, $a\mathbf e_j+\mathbf e_k$ and $\mathbf e_j+a\mathbf e_k$.
By \cref{app:PD:lem13}(i) their values at these three nodes are the columns of
\[
\begin{pmatrix}1&0&0\\ a&0&a(1+a)\\ a&a(1+a)&0\end{pmatrix},
\]
whose determinant is $-a^2(1+a)^2\ne0$.
So $\omega$ vanishes at these three nodes.

(b) Let $\{j,k\}$ be a pair of binary indices.
The function $x_jx_k$ vanishes at all low nodes except $\mathbf e_j+\mathbf e_k$.
So $\omega(\mathbf e_j+\mathbf e_k)=0$.

(c) Fix a ternary index $j$.
For a binary index $b$ the functions $x_bx_j$ and $\rho_bx_j$ belong to $\mathfrak F$; for the second take $q_b=x_j$, which has degree one.
The function $x_bx_j$ vanishes at all low nodes except $\mathbf e_b+\mathbf e_j$ and $\mathbf e_b+a\mathbf e_j$, where its values are $1$ and $a$.
The function $\rho_bx_j$ vanishes at the nodes with $j$th coordinate zero and at $\mathbf e_j$, by \cref{app:PD:lem13}(ii).
At the nodes of the pairs $\{j,i\}$ with $i$ ternary the weight $\omega$ is zero by (a).
At the nodes of the pairs $\{b',j\}$ with $b'$ binary its values are, by \cref{app:PD:lem13}(ii),
\[
(\rho_bx_j)(\mathbf e_{b'}+\mathbf e_j)=\begin{cases}0&b'=b\\1-a&b'\ne b\end{cases},\qquad
(\rho_bx_j)(\mathbf e_{b'}+a\mathbf e_j)=\begin{cases}a^2(1-a)&b'=b\\0&b'\ne b\end{cases}.
\]
Write $\omega_{b'}=\omega(\mathbf e_{b'}+\mathbf e_j)$ and $\omega'_{b'}=\omega(\mathbf e_{b'}+a\mathbf e_j)$.
The two functions give
\[
\omega_b+a\,\omega'_b=0,\qquad(1-a)\sum_{b'\ne b}\omega_{b'}+a^2(1-a)\,\omega'_b=0 .
\]
Eliminating the $\omega_{b'}$ we get $a(1-a)\bigl(a\,\omega'_b-\sum_{b'\ne b}\omega'_{b'}\bigr)=0$ for every binary $b$.
This is the linear system with the matrix $a(1-a)\bigl((a+1)I_c-\mathbf 1\bigr)$, where $I_c$ is the identity matrix of size $c$ and $\mathbf 1$ is the square matrix with all entries one.
Its determinant is
\[
\bigl(a(1-a)\bigr)^c(a+1)^{c-1}(a+1-c),
\]
since $\mathbf 1$ has the eigenvalue $c$ once and the eigenvalue $0$ with multiplicity $c-1$; the formula is an identity between polynomials and holds in every characteristic.
The determinant is a nonzero polynomial in $a$ in every characteristic.
So for general $a$ all $\omega'_{b'}$ vanish, and then all $\omega_{b'}$.

(d) By (a), (b), (c) the weight $\omega$ vanishes at all nodes whose support has two elements.
The functions $x_i$ and $1$ belong to $\mathfrak F$.
The first gives $\omega(\mathbf e_i)=0$, and then the second gives $\omega(0)=0$.
\end{proof}

\subsubsection*{The nodes of larger support}

It remains to reach the values of $\mathfrak F$ at the high nodes.
For a ternary index $i$ and a pair $\{j,k\}$ that does not contain $i$ we use the function
\[
P_{i;jk}=(\rho_i-1)\,x_jx_k
\]
on the set of nodes.
At a low node the product $x_jx_k$ is not zero only if the node is a node of the pair $\{j,k\}$, and there $i$ is inactive and $\rho_i=1$.
So these functions vanish at all low nodes, and they will be shown to span all functions on the high nodes.

For a high node $\nu$ we define its baseline $\bar\rho(\nu)$ as the value of $\rho_i(\nu)-1$ at the ternary indices $i$ that are inactive at $\nu$.
By \cref{app:PD:lem13} it does not depend on $i$:
\[
\bar\rho(\nu)=a\ \text{for a triple node},\qquad
\bar\rho(\nu)=2a+1-\frac1a\ \text{in (II)},\qquad
\bar\rho(\nu)=4a+6-\frac6a\ \text{in (III)},
\]
the last two for the lifted nodes.
We also put
\[
\delta_A=-\frac{a^2}{a-1},\qquad\delta_1=\frac{1+a-a^2}{a-1},\qquad\chi=\frac{a\delta_1}{\delta_A}=\frac{a^2-a-1}{a} .
\]

\begin{lemma}\label{app:PD:lem15}
\begin{enumerate}[label=(\roman*)]
\item The functions $P_{i;jk}$ belong to $\mathfrak F$ and vanish at all low nodes.
\item Suppose that $a$ satisfies the conclusion of \cref{app:PD:lem14}, and that the only function $w$ on the set of high nodes with $\sum_\nu w(\nu)P_{i;jk}(\nu)=0$ for all $i$ and $\{j,k\}$ is $w=0$, the sum being over the high nodes.
Then $\mathfrak F$ is the space of all functions on the set of nodes.
\item Let $w$ be a function on the set of high nodes and, for a pair $\{j,k\}$, put
\[
\sigma_{jk}=\sum_{\nu\supseteq\{j,k\}}w(\nu)\,\nu_j\nu_k\,\bar\rho(\nu),
\]
where the sum is over the high nodes whose support contains $j$ and $k$.
Then $\sum_\nu w(\nu)P_{i;jk}(\nu)=0$ if and only if
\begin{equation}\label{eq:PD:dual}
\sigma_{jk}+\sum_{\nu\supseteq\{i,j,k\}}w(\nu)\,\nu_j\nu_k\bigl(\rho_i(\nu)-1-\bar\rho(\nu)\bigr)=0,
\end{equation}
the sum being over the high nodes whose support contains $i$, $j$ and $k$.
We call \eqref{eq:PD:dual} the equation $(i;jk)$.
\item Let $\nu=\nu(S,d)$ be a triple node with $S=\{i,j,k\}$ and $i$ ternary.
Then $\nu_j\nu_k(\rho_i(\nu)-1-\bar\rho(\nu))$ equals $\delta_A$ if $d=i$ and $a\delta_1$ if $d\ne i$.
\end{enumerate}
\end{lemma}

\begin{proof}
(i) Since $i$ is ternary, we may take $q_i=x_jx_k$ and $q_H=-x_jx_k$ in the definition of $\mathfrak F$, and all other polynomials zero.
This gives $P_{i;jk}$.
The vanishing at the low nodes was explained before the lemma, using \cref{app:PD:lem13}(i).

(ii) The hypothesis says, by duality, that the restrictions of the functions $P_{i;jk}$ to the set of high nodes span the space of all functions on that set.
Let $\phi$ be a function on the set of nodes.
By \cref{app:PD:lem14} there is $F_1\in\mathfrak F$ that agrees with $\phi$ at the low nodes.
The function $\phi-F_1$ vanishes at the low nodes, and it agrees at the high nodes with a combination of the $P_{i;jk}$.
These vanish at the low nodes as well, so $\phi-F_1$ is this combination and lies in $\mathfrak F$.

(iii) The product $\nu_j\nu_k$ is zero unless the support of $\nu$ contains $j$ and $k$.
For such a node $\rho_i(\nu)-1=\bar\rho(\nu)$ if $i$ is inactive at $\nu$, and the sum $\sum_\nu w(\nu)(\rho_i(\nu)-1)\nu_j\nu_k$ splits as stated.

(iv) If $d=i$, then $\nu_j=\nu_k=1$ and $\rho_i(\nu)=-1/(a-1)$ by \cref{app:PD:lem13}(i), so the value is $-1/(a-1)-1-a=\delta_A$.
If $d\ne i$, then $d\in\{j,k\}$, so $\nu_j\nu_k=a$, and $\rho_i(\nu)=a/(a-1)$, so the value is $a(a/(a-1)-1-a)=a\delta_1$.
\end{proof}

From now on $w$ denotes a function on the set of high nodes that satisfies all the equations $(i;jk)$.
We have to show that $w=0$, for general $a$.
The scalars $\delta_A$, $\delta_1$, $\delta_A-\delta_1=-(1+a)/(a-1)$ and $\chi$ are nonzero rational functions of $a$ in every characteristic, as their numerators show.
The function $\chi$ has a pole at $a=0$, because its numerator has constant term $-1$.
Hence $\chi^s$ has a pole or a zero at $a=0$ for every integer $s\ne0$, and $\chi^s\ne1$; in particular $\chi\ne1$.

The first tool eliminates the weights of the triple nodes on the triples through one pair, when these nodes are the only ones involved.

\begin{lemma}\label{app:PD:lem16}
Let $\{j,k\}$ be a pair of indices with the following properties.
\begin{enumerate}[label=(\alph*)]
\item Every high node $\nu$ whose support contains $\{j,k\}$ and with $w(\nu)\ne0$ is a triple node, and the third index of its support is ternary.
\item For every ternary $i\notin\{j,k\}$ the set $\mathcal D(\{i,j,k\})$ has one element.
\end{enumerate}
Then, for general $a$, the weight $w$ vanishes at every high node whose support contains $\{j,k\}$.
\end{lemma}

\begin{proof}
For a ternary index $i\notin\{j,k\}$ let $\nu_i$ be the only triple node with support $\{i,j,k\}$, let $d_i$ be its distinguished index, and put $S_i=w(\nu_i)\,(\nu_i)_j(\nu_i)_k$.
Let $\delta(i)=\delta_A$ if $d_i=i$ and $\delta(i)=\delta_1$ if $d_i\ne i$.
By (a) and the definition of the baseline, $\sigma_{jk}=a\sum_iS_i$, the sum over the ternary $i\notin\{j,k\}$.
By (a), the only high node with nonzero weight whose support contains $\{i,j,k\}$ is $\nu_i$.
If $d_i=i$ then $(\nu_i)_j(\nu_i)_k=1$, and if $d_i\ne i$ then $(\nu_i)_j(\nu_i)_k=a$.
So by \cref{app:PD:lem15}(iv) the equation $(i;jk)$ reads
\[
a\sum_tS_t+\delta(i)\,S_i=0 .
\]
Hence $\delta(i)S_i$ has the same value $D_*=-a\sum_tS_t$ for all $i$.
Let $\alpha$ be the number of indices $i$ with $\delta(i)=\delta_A$ and $\beta$ the number of those with $\delta(i)=\delta_1$.
Then $\sum_tS_t=D_*(\alpha/\delta_A+\beta/\delta_1)$, and therefore
\[
D_*\Bigl(1+\frac{\alpha a}{\delta_A}+\frac{\beta a}{\delta_1}\Bigr)=0 .
\]
Here $a/\delta_A=-(a-1)/a$ has a pole at $a=0$, and $a/\delta_1=a(a-1)/(1+a-a^2)$ is regular there with value $0$.
If $\alpha$ is not zero in $k$, the factor in parentheses has a pole at $a=0$; otherwise its value at $a=0$ is $1$.
In both cases it is a nonzero rational function.
The numbers $\alpha$ and $\beta$ can take only finitely many values, so for general $a$ the factor is not zero, $D_*=0$, and all $S_i$ vanish.
Since $\nu_j\nu_k\ne0$ at the nodes in question, $w(\nu_i)=0$ for all $i$.
Together with (a) this proves the lemma.
\end{proof}

The second tool treats the triples $\{1,2,j\}$ of configurations (I) and (II), which carry two or three triple nodes.
We call them the special triples of these configurations.

\begin{lemma}\label{app:PD:lem17}
Consider configuration (I) or (II).
Suppose that $w$ vanishes at every high node whose support contains a binary index and at least two ternary indices.
Then, for general $a$, the weight $w$ vanishes at every triple node whose support consists of ternary indices.
\end{lemma}

\begin{proof}
A high node whose support contains two ternary indices is either a triple node or, by hypothesis, a node with zero weight; the lifted node of (II) has only one ternary coordinate.

Step 1 (triples that are not special).
Let $\{j,k\}$ be a pair of ternary indices with $j,k\ge3$.
A triple $\{i,j,k\}$ with $i$ ternary does not contain both $1$ and $2$, so it is not special and $\mathcal D(\{i,j,k\})$ has one element.
The high nodes with nonzero weight whose support contains $\{j,k\}$ are triple nodes with a ternary third index.
By \cref{app:PD:lem16}, for general $a$ the weight $w$ vanishes at all of them.
Every triple of ternary indices that is not special contains two indices that are at least $3$.
So $w$ vanishes at all triple nodes on ternary triples that are not special.

Step 2 (the special triples $\{1,2,j\}$ with $j\ge4$).
There are two nodes, $\nu(\{1,2,j\},1)=a\mathbf e_1+\mathbf e_2+\mathbf e_j$ and $\nu(\{1,2,j\},j)=\mathbf e_1+\mathbf e_2+a\mathbf e_j$; write $w_1$ and $w_j$ for their weights.
Since $r\ge4$, there is a ternary index $i\notin\{1,2,j\}$.
The high nodes whose support contains $\{1,j,i\}$ have zero weight by Step 1 and the hypothesis, so the equation $(i;1j)$ says $\sigma_{1j}=0$.
The high nodes with nonzero weight whose support contains $\{1,j\}$ are the two nodes on $\{1,2,j\}$, so $\sigma_{1j}=a\cdot a\,(w_1+w_j)$.
In the same way the equation $(i;2j)$ gives $0=\sigma_{2j}=a\,(w_1+a\,w_j)$.
The determinant of the system $a(w_1+w_j)=0$, $w_1+aw_j=0$ is $a(a-1)\ne0$, so $w_1=w_j=0$.

Step 3 (the special triple $\{1,2,3\}$).
There are three nodes, with distinguished index $1$, $2$ and $3$; write $w_1$, $w_2$, $w_3$ for their weights.
As in Step 2, the equations $(i;13)$ and $(i;23)$ for a ternary $i\notin\{1,2,3\}$ give $\sigma_{13}=\sigma_{23}=0$, and
\[
\sigma_{13}=a\bigl(a\,w_1+w_2+a\,w_3\bigr),\qquad\sigma_{23}=a\bigl(w_1+a\,w_2+a\,w_3\bigr).
\]
The equation $(2;13)$ has $\sigma_{13}=0$ and, by \cref{app:PD:lem15}(iv), the local terms $a\delta_1w_1+\delta_Aw_2+a\delta_1w_3$.
From $a(w_1+w_3)=-w_2$ we get $(\delta_A-\delta_1)w_2=0$, hence $w_2=0$ and $w_1=-w_3$.
Then $\sigma_{23}=0$ gives $(a-1)w_3=0$, and all three weights vanish.
\end{proof}

\begin{proposition}\label{app:PD:prop5}
Let $c\le2$ and $r\ge4$, and consider configuration (I).
For general $a$ the space $\mathfrak F$ consists of all functions on the set of nodes.
\end{proposition}

\begin{proof}
By \cref{app:PD:lem15}(ii) it suffices to show that $w=0$.
There are no lifted nodes.

Step 1 (two binary indices).
Let $c=2$ and $N_2=\{b,b'\}$.
The high nodes whose support contains $\{b,b'\}$ are the triple nodes $\nu(\{b,b',i\},i)$ with $i$ ternary, and $\mathcal D(\{b,b',i\})=\{i\}$.
By \cref{app:PD:lem16} their weights vanish.

Step 2 (one binary index).
Let $b$ be binary and $j$ ternary.
The high nodes whose support contains $\{b,j\}$ are the triple nodes on $\{b,j,i\}$ with $i$ ternary, for which $\mathcal D$ has one element because the triple is not special, and the triple nodes on $\{b,b',j\}$ with $b'$ binary, whose weights vanish by Step 1.
By \cref{app:PD:lem16} the weights of the nodes on the triples $\{b,j,i\}$ vanish.

Now $w$ vanishes at every high node whose support contains a binary index, and \cref{app:PD:lem17} gives $w=0$.
\end{proof}

\begin{proposition}\label{app:PD:prop6}
Let $c=3$ and $r\ge4$, and consider configuration (II).
For general $a$ the space $\mathfrak F$ consists of all functions on the set of nodes.
\end{proposition}

\begin{proof}
Again it suffices to show that $w=0$.
Let $\lambda=\lambda(N_2)=\sum_{b\in N_2}\mathbf e_b+a\,\mathbf e_\tau$ be the lifted node and $v=w(\lambda)$.
Its support contains one ternary index, $\tau$.
By \cref{app:PD:lem13}(iii) its baseline is $\bar\rho_\lambda=2a+1-1/a$, and
\[
\epsilon=\rho_\tau(\lambda)-1-\bar\rho_\lambda=-\frac{a+1}{a(a-1)}-\Bigl(2a+2-\frac1a\Bigr)=-\frac{2(a^3-a+1)}{a(a-1)} .
\]

Step A (one binary and two ternary indices).
Fix a binary index $b$.
For two ternary indices $i\ne j$ the triple $\{b,i,j\}$ carries one triple node, with distinguished index $d\in\{i,j\}$; write $w_{ij}$ for its weight.
It is the only high node whose support contains $\{b,i,j\}$, since $\lambda$ has one ternary coordinate.
By \cref{app:PD:lem15}(iv) the equations $(i;bj)$ and $(j;bi)$ read
\[
\sigma_{bj}+a\delta_1w_{ij}=0,\quad\sigma_{bi}+\delta_Aw_{ij}=0\quad\text{if }d=j;\qquad
\sigma_{bj}+\delta_Aw_{ij}=0,\quad\sigma_{bi}+a\delta_1w_{ij}=0\quad\text{if }d=i .
\]
In the first case $\sigma_{bj}=\chi\,\sigma_{bi}$, in the second $\sigma_{bi}=\chi\,\sigma_{bj}$.
Let $i,j,k$ be three ternary indices.
Going around the triangle, we find $\sigma_{bi}=\chi^s\sigma_{bi}$ with $s\in\{\pm1,\pm3\}$, the sum of three signs.
Since $\chi^s\ne1$, for general $a$ we get $\sigma_{bi}=0$.
Every ternary index lies in such a triangle, as $r\ge3$.
So all $\sigma_{bj}$ vanish, and then the weights of all triple nodes on the triples $\{b,i,j\}$ vanish, since $\delta_A$ and $a\delta_1$ are not zero.

Step B (three ternary indices).
Now $w$ vanishes at every high node whose support contains a binary index and two ternary indices.
By \cref{app:PD:lem17} it vanishes at all triple nodes on ternary triples.

Step C (two binary indices, and the lifted node).
For a pair $\{b,b'\}$ of binary indices and a ternary index $j$ let $z(b,b';j)$ be the weight of the triple node $\nu(\{b,b',j\},j)$.
The high nodes whose support contains $\{b,b'\}$ are these triple nodes and $\lambda$.
So $\sigma_{bb'}=a\sum_tz(b,b';t)+\bar\rho_\lambda v$, and the equation $(i;bb')$ for a ternary index $i$ reads
\begin{equation}\label{eq:PD:c3-A}
\sigma_{bb'}+\delta_A\,z(b,b';i)+[i=\tau]\,\epsilon\,v=0,
\end{equation}
where $[i=\tau]$ is $1$ if $i=\tau$ and $0$ otherwise.
For a binary index $b$ and a ternary index $j$ we know $\sigma_{bj}=0$ from Step A.
The high nodes with nonzero weight whose support contains $\{b,j\}$ are the nodes $\nu(\{b,b',j\},j)$, at which $\nu_b\nu_j=a$, and $\lambda$ if $j=\tau$, at which $\lambda_b\lambda_\tau=a$.
Dividing $\sigma_{bj}=0$ by $a^2$ we get
\begin{equation}\label{eq:PD:c3-B}
\sum_{b'\ne b}z(b,b';j)+[j=\tau]\,\frac{\bar\rho_\lambda}{a}\,v=0 .
\end{equation}
Sum \eqref{eq:PD:c3-A} over the two binary indices $b'\ne b$ and use \eqref{eq:PD:c3-B} with $j=i$:
\[
\sum_{b'\ne b}\sigma_{bb'}+[i=\tau]\Bigl(2\epsilon-\frac{\delta_A\bar\rho_\lambda}{a}\Bigr)v=0 .
\]
The factor $2$ counts the two pairs $\{b,b'\}$ with $b'\ne b$, both contained in the support of $\lambda$; no division is involved.
Taking for $i$ a ternary index other than $\tau$ we get $\sum_{b'\ne b}\sigma_{bb'}=0$, and then taking $i=\tau$ we get
\[
\Bigl(2\epsilon-\frac{\delta_A\bar\rho_\lambda}{a}\Bigr)v=-\frac{2a^3-a^2-3a+4}{a(a-1)}\,v=0 .
\]
The coefficient of $a^2$ in the numerator is $-1$, so the numerator is not zero in any characteristic, and $v=0$ for general $a$.
Now $\sigma_{bb'}=a\sum_tz(b,b';t)$, and \eqref{eq:PD:c3-A} reads $\delta_Az(b,b';i)+a\sum_tz(b,b';t)=0$ for all ternary $i$.
The matrix of this system is $\delta_AI_r+a\mathbf 1$, with determinant $\delta_A^{\,r}(1+ra/\delta_A)$.
Here $ra/\delta_A=-r(a-1)/a$ has a pole at $a=0$ if $r\ne0$ in $k$, and is zero otherwise, so the determinant is a nonzero rational function.
For general $a$ all $z(b,b';i)$ vanish.

The high nodes of configuration (II) are the triple nodes with one, two or three ternary indices and $\lambda$, and we have shown that $w$ vanishes at all of them.
\end{proof}

\subsubsection*{Lifted nodes with two channels}

When $c\ge4$ the lifted nodes of configuration (II) no longer suffice: there are $\binom c3$ triples of binary indices, and the dual equations of the lifted nodes must be separated from each other.
In configuration (III) each binary triple $J$ is moved off its coordinate subspace by three ternary coordinates, one equal to $a$ and two equal to $1$.
The three ternary indices form a triple $S$, and the choice of the index with value $a$ gives two channels for each $S$.
The weights of the lifted nodes then enter the dual equations through vectors attached to the channels, and the proof that they vanish becomes a statement about linear independence.

Let $c\ge4$ and $r\ge7$, and put $N_3'=\{2,\dots,r\}$.
A triple $S\subseteq N_3'$ is called allowed if it does not contain both $2$ and $3$ and if $S\ne\{2,4,5\}$.
The triples of $N_3'$ that contain $2$ and $3$ are $r-3$ in number, so the number of allowed triples is $\binom{r-1}3-(r-3)-1$.
We put
\[
m_{\mathrm{ch}}=2\Bigl(\binom{r-1}{3}-(r-3)-1\Bigr),\qquad m_{\mathrm{pr}}=\binom{r-1}{2}-1 .
\]

\begin{definition}\label{app:PD:def4}
Let $S=\{p_1<p_2<p_3\}$ be an allowed triple.
Its two channels are $(S,p_2)$ and $(S,p_3)$; so there are $m_{\mathrm{ch}}$ channels.
A channel assignment is a map $s$ from the set of triples of binary indices to the set of channels.
Given a channel assignment, the lifted node of a binary triple $J$ with $s(J)=(S,d)$ is
\[
\lambda(J)=\sum_{b\in J}\mathbf e_b+\sum_{p\in S}\mathbf e_p+(a-1)\,\mathbf e_d .
\]
Its coordinates are $1$ on $J$ and on $S\setminus\{d\}$, and $a$ at $d$.
\end{definition}

The lifted nodes have supports of size six, and the lifted nodes of different binary triples have different supports.
They have the form of \cref{app:PD:lem11}(iv) with $u_3=2$, so (N2) holds with $\kappa=-(a-1)(6a+9)$.

For a lifted node $\lambda$ and a ternary index $p$ that is active at $\lambda$, \cref{app:PD:lem13}(iii) gives $\rho_p(\lambda)-1-\bar\rho(\lambda)=\epsilon_A$ if $\lambda_p=a$ and $\epsilon_1$ if $\lambda_p=1$, where
\[
\begin{aligned}
\epsilon_A&=\frac{2(a-3)}{a(a-1)}-\Bigl(4a+7-\frac6a\Bigr)=-\frac{4a^3+3a^2-15a+12}{a(a-1)},\\
\epsilon_1&=\frac{3a^2+2a-9}{1-a}-\Bigl(4a+7-\frac6a\Bigr)=-\frac{7a^3+5a^2-22a+6}{a(a-1)} .
\end{aligned}
\]
For a channel $s=(S,d)$ and $p\in S$ put $x_p(s)=a$ and $\epsilon_p(s)=\epsilon_A$ if $p=d$, and $x_p(s)=1$ and $\epsilon_p(s)=\epsilon_1$ if $p\ne d$.

Let $K=k(a)$ be the field of rational functions, and let $\Pi$ be the vector space over $K$ with basis $e_{pq}$, one vector for each pair $\{p<q\}$ of indices in $N_3'$.
The channel vector of a channel $s=(S,d)$ is
\[
\psi_s=\sum_{\substack{p<q\\ p,q\in S}}\Bigl(\delta_1\,x_q(s)\,\epsilon_p(s)-\frac{\delta_A}{a}\,x_p(s)\,\epsilon_q(s)\Bigr)e_{pq}\in\Pi .
\]
For an allowed triple $S=\{p_1<p_2<p_3\}$ this gives
\begin{equation}\label{eq:PD:channel-vectors}
\psi_{(S,p_2)}=\eta\,e_{p_1p_2}+\zeta\,e_{p_1p_3}+\xi\,e_{p_2p_3},\qquad
\psi_{(S,p_3)}=\zeta\,e_{p_1p_2}+\eta\,e_{p_1p_3}+\eta\,e_{p_2p_3},
\end{equation}
with
\[
\begin{aligned}
\eta&=a\delta_1\epsilon_1-\frac{\delta_A}{a}\epsilon_A=\frac{(a+1)(7a^3-2a^2-31a+18)}{a-1},\\
\zeta&=\epsilon_1\Bigl(\delta_1-\frac{\delta_A}{a}\Bigr)=\frac{(a^2-2a-1)(7a^3+5a^2-22a+6)}{a(a-1)^2},\\
\xi&=\delta_1\epsilon_A-\delta_A\epsilon_1=-\frac{3(a+1)(a^2+3a+4)}{a} .
\end{aligned}
\]
The first expressions follow from the definition by inspection, and the closed forms by substituting $\delta_A$, $\delta_1$, $\epsilon_A$, $\epsilon_1$.
No channel vector has a component along $e_{23}$, because an allowed triple does not contain both $2$ and $3$.

\begin{lemma}\label{app:PD:lem18}
In every characteristic the channel vectors span the subspace of $\Pi$ of the vectors whose coordinate at $e_{23}$ is zero.
This subspace has dimension $m_{\mathrm{pr}}$.
\end{lemma}

\begin{proof}
Let $F=\{f_1<f_2<f_3<f_4\}\subseteq N_3'$ be a set of four indices all of whose triples are allowed.
Consider the six channels of the three triples of $F$ that contain $f_1$.
In the basis $e_{f_1f_2}$, $e_{f_1f_3}$, $e_{f_1f_4}$, $e_{f_2f_3}$, $e_{f_2f_4}$, $e_{f_3f_4}$ of the pairs of $F$, their channel vectors are, by \eqref{eq:PD:channel-vectors}, the rows of
\[
\begin{pmatrix}
\eta&\zeta&0&\xi&0&0\\
\zeta&\eta&0&\eta&0&0\\
\eta&0&\zeta&0&\xi&0\\
\zeta&0&\eta&0&\eta&0\\
0&\eta&\zeta&0&0&\xi\\
0&\zeta&\eta&0&0&\eta
\end{pmatrix},
\]
the rows being the channels $(\{f_1,f_2,f_3\},f_2)$, $(\{f_1,f_2,f_3\},f_3)$, $(\{f_1,f_2,f_4\},f_2)$, $(\{f_1,f_2,f_4\},f_4)$, $(\{f_1,f_3,f_4\},f_3)$, $(\{f_1,f_3,f_4\},f_4)$.
The determinant of this matrix is
\[
-\eta\,(\eta-\xi)\,(\eta+\zeta)\,(\eta^2-\xi\zeta)\,(\xi-\zeta)=\frac{(a+1)^3P_3P_4P_5P_6P_9}{a^5(a-1)^8},
\]
where
\[
\begin{aligned}
P_3&=7a^3-2a^2-31a+18,\\
P_4&=7a^4+a^3-25a^2+21a-12,\\
P_5&=10a^5-3a^4-39a^3+27a^2+7a+6,\\
P_6&=7a^6+5a^5-47a^4-19a^3+76a^2-8a-6,\\
P_9&=49a^9+21a^8-437a^7-18a^6+1151a^5-551a^4-825a^3+936a^2+66a-72 .
\end{aligned}
\]
In detail, $\eta=(a+1)P_3/(a-1)$, $\eta-\xi=(a+1)P_4/(a(a-1))$, $\eta+\zeta=P_6/(a(a-1)^2)$, $\eta^2-\xi\zeta=(a+1)P_9/(a^2(a-1)^2)$ and $\xi-\zeta=-P_5/(a(a-1)^2)$.
The greatest common divisor of the coefficients of each $P_i$ is $1$, so no $P_i$ becomes the zero polynomial modulo a prime, and the determinant is a nonzero element of $K$ in every characteristic.
Hence the span of the channel vectors contains every $e_{pq}$ with $p,q\in F$.

Let $\{p,q\}\subseteq N_3'$ be a pair other than $\{2,3\}$.
Remove from $N_3'$ one element of $\{2,3\}\setminus\{p,q\}$ and one element of $\{2,4,5\}\setminus\{p,q\}$.
At least $r-3\ge4$ indices remain, among them $p$ and $q$; let $F$ consist of $p$, $q$ and two further remaining indices.
No triple of $F$ contains both $2$ and $3$, and none is $\{2,4,5\}$, so all triples of $F$ are allowed, and $e_{pq}$ lies in the span.
So the span contains all $e_{pq}$ with $\{p,q\}\ne\{2,3\}$, and it is contained in the subspace of the vectors with zero coordinate at $e_{23}$.
The dimension of this subspace is $\binom{r-1}2-1=m_{\mathrm{pr}}$.
\end{proof}

The channels have to be assigned to the binary triples so that the lifted nodes can be told apart.
This is done by a linear version of the theorem on systems of distinct representatives, which we prove first.

\begin{lemma}\label{app:PD:lem19}
Let $X_1,\dots,X_m$ be subspaces of a vector space over a field, and suppose that $\dim\sum_{i\in I}X_i\ge\abs I$ for every set $I\subseteq\{1,\dots,m\}$.
Then there are vectors $y_i\in X_i$ that are linearly independent.
\end{lemma}

\begin{proof}
We use induction on $m$.
For $m=1$ the space $X_1$ is not zero, and we take any nonzero $y_1$.
Let $m\ge2$.

Suppose first that some nonempty proper subset $I$ is tight, that is, $\dim\sum_{i\in I}X_i=\abs I$.
The family $(X_i)_{i\in I}$ satisfies the hypothesis, and by induction there are independent $y_i\in X_i$ for $i\in I$; they form a basis of $Y=\sum_{i\in I}X_i$.
For a set $I'$ of indices outside $I$ we have
\[
\dim\Bigl(\sum_{i\in I'}X_i+Y\Bigr)\Big/Y=\dim\sum_{i\in I\cup I'}X_i-\abs I\ge\abs{I'} .
\]
So the images of the $X_i$ with $i\notin I$ in the quotient by $Y$ satisfy the hypothesis, and by induction there are $y_i\in X_i$ for $i\notin I$ whose images in the quotient are independent.
Together with the $y_i$ for $i\in I$ they are independent.

Suppose now that no nonempty proper subset is tight.
Choose a nonzero $y_1\in X_1$ and pass to the quotient by the line spanned by $y_1$.
For a nonempty set $I'\subseteq\{2,\dots,m\}$ the dimension of the image of $\sum_{i\in I'}X_i$ is at least $\dim\sum_{i\in I'}X_i-1\ge\abs{I'}$, because $I'$ is not tight.
By induction there are $y_i\in X_i$, $i\ge2$, with independent images in the quotient, and together with $y_1$ they are independent.
\end{proof}

For a triple $J$ of binary indices let $\mathbf 1_J\in K^{N_2}$ be its indicator vector, and let $(e_s)$ be the standard basis of $K^{m_{\mathrm{ch}}}$, indexed by the channels.

\begin{lemma}\label{app:PD:lem20}
Let $c\ge4$ and $r\ge7$, and assume \eqref{eq:PD:capacity}, that is, $\binom c3\le m_{\mathrm{ch}}+(c-1)m_{\mathrm{pr}}$.
Then there is a channel assignment $s$ such that the $\binom c3$ vectors
\begin{equation}\label{eq:PD:combined-columns}
\mathbf 1_J\otimes\psi_{s(J)}\oplus e_{s(J)}\ \in\ \bigl(K^{N_2}\otimes\Pi\bigr)\oplus K^{m_{\mathrm{ch}}},
\end{equation}
one for each binary triple $J$, are linearly independent over $K$.
\end{lemma}

\begin{proof}
Step 1 (the spaces $L_J$).
Let $\varphi\colon K^{m_{\mathrm{ch}}}\to\Pi$ be the linear map with $\varphi(e_s)=\psi_s$, and let $\Psi$ be its image, of dimension $m_{\mathrm{pr}}$ by \cref{app:PD:lem18}.
For a binary triple $J$ the span $L_J$ of the vectors $\mathbf 1_J\otimes\psi_s\oplus e_s$, over all channels $s$, is the graph
\[
L_J=\bigl\{\mathbf 1_J\otimes\varphi(y)\oplus y:\ y\in K^{m_{\mathrm{ch}}}\bigr\},
\]
of dimension $m_{\mathrm{ch}}$.
Let $\mathcal D$ be a nonempty set of binary triples, fix $J_0\in\mathcal D$, and let $X_{\mathcal D}$ be the span of the vectors $\mathbf 1_J-\mathbf 1_{J_0}$, $J\in\mathcal D$.
Since $\mathbf 1_J\otimes\varphi(y)\oplus y=(\mathbf 1_{J_0}\otimes\varphi(y)\oplus y)+((\mathbf 1_J-\mathbf 1_{J_0})\otimes\varphi(y)\oplus0)$, we have
\[
\sum_{J\in\mathcal D}L_J=L_{J_0}+\bigl(X_{\mathcal D}\otimes\Psi\oplus0\bigr).
\]
The sum is direct, because a vector of $L_{J_0}$ with second component zero is zero.
Hence $\dim\sum_{J\in\mathcal D}L_J=m_{\mathrm{ch}}+m_{\mathrm{pr}}\dim X_{\mathcal D}$.
Let $\varrho(\mathcal D)$ be the rank of the augmented vectors $(\mathbf 1_J,1)\in K^{N_2}\oplus K$, $J\in\mathcal D$.
They span the same space as $(\mathbf 1_{J_0},1)$ and the vectors $(\mathbf 1_J-\mathbf 1_{J_0},0)$, and the first is not in the span of the others, so $\dim X_{\mathcal D}=\varrho(\mathcal D)-1$.

Step 2 (a lower bound for $\varrho(\mathcal D)$).
The augmented vectors of all binary triples have rank $c$.
Indeed, for distinct binary indices $b,b'$ choose two further binary indices $u,u'$, which is possible as $c\ge4$; the difference of the augmented vectors of $\{b,u,u'\}$ and $\{b',u,u'\}$ is $(\mathbf e_b-\mathbf e_{b'},0)$.
These differences span the vectors $(y,0)$ with $\sum_by_b=0$, a space of dimension $c-1$, and every augmented vector has last coordinate $1$.
This holds in every characteristic, including characteristic three, where the vectors $\mathbf 1_J$ alone have rank only $c-1$.
Choose binary triples $B_1,\dots,B_c$ with independent augmented vectors.
For a permutation $\pi$ of $N_2$ the triples $\pi(B_1),\dots,\pi(B_c)$ have independent augmented vectors as well, since $\pi$ permutes the coordinates.
For fixed $i$, as $\pi$ runs over the $c!$ permutations, $\pi(B_i)$ runs over the $\binom c3$ binary triples, each one $c!/\binom c3$ times.
So the number of pairs $(\pi,i)$ with $\pi(B_i)\in\mathcal D$ is $c\cdot c!\,\abs{\mathcal D}/\binom c3$, and some $\pi$ has at least $c\abs{\mathcal D}/\binom c3$ of the triples $\pi(B_i)$ in $\mathcal D$.
Hence $\varrho(\mathcal D)\ge c\abs{\mathcal D}/\binom c3$.

Step 3 (the condition of \cref{app:PD:lem19}).
By Steps 1 and 2,
\[
\dim\sum_{J\in\mathcal D}L_J\ \ge\ m_{\mathrm{ch}}-m_{\mathrm{pr}}+\frac{c\,m_{\mathrm{pr}}}{\binom c3}\,\abs{\mathcal D}.
\]
We have $m_{\mathrm{ch}}-m_{\mathrm{pr}}=(2r^3-15r^2+19r+12)/6$, which is $16$ at $r=7$ and increases with $r$ for $r\ge5$; so $m_{\mathrm{ch}}\ge m_{\mathrm{pr}}$.
If $c\,m_{\mathrm{pr}}\ge\binom c3$, the right side is at least $\abs{\mathcal D}$.
Otherwise the right side minus $\abs{\mathcal D}$ decreases with $\abs{\mathcal D}$, and for $\abs{\mathcal D}=\binom c3$ it equals $m_{\mathrm{ch}}+(c-1)m_{\mathrm{pr}}-\binom c3\ge0$.
In both cases $\dim\sum_{J\in\mathcal D}L_J\ge\abs{\mathcal D}$.

Step 4 (the assignment).
By \cref{app:PD:lem19} there are linearly independent vectors $y_J\in L_J$, one for each binary triple $J$.
Write $y_J=\sum_s\gamma_{J,s}(\mathbf 1_J\otimes\psi_s\oplus e_s)$ with $\gamma_{J,s}\in K$.
The exterior product of the $y_J$ is not zero.
Expanding it multilinearly, we get a sum, over all choices of one channel $s(J)$ for each $J$, of $\prod_J\gamma_{J,s(J)}$ times the exterior product of the vectors \eqref{eq:PD:combined-columns}.
Some term is not zero, and its choice of channels is the required assignment.
\end{proof}

The assignment may depend on the characteristic of $k$.
This is allowed: \cref{app:PD:prop2} needs one witness in each characteristic, and not a construction that is the same in all of them.

\begin{proposition}\label{app:PD:prop7}
Let $c\ge4$, $r\ge7$, and assume \eqref{eq:PD:capacity}.
Consider configuration (III) with a channel assignment as in \cref{app:PD:lem20}.
For general $a$ the space $\mathfrak F$ consists of all functions on the set of nodes.
\end{proposition}

\begin{proof}
By \cref{app:PD:lem15}(ii) it suffices to show that $w=0$.
For a binary index $b$ and a channel $s$ put
\[
\Omega_{b,s}=\sum_{J\ni b,\ s(J)=s}w(\lambda(J)),\qquad\Omega_s=\sum_{s(J)=s}w(\lambda(J)) .
\]
Recall that in configuration (III) the triple node of a triple that is not special has the smallest ternary index of the triple as its distinguished index.

Step A (one binary and two ternary indices).
Fix a binary index $b$.
For ternary indices $j<i$ let $w_b(j,i)$ be the weight of the triple node $\nu(\{b,j,i\},j)$.
The high nodes whose support contains $\{b,j,i\}$ are this node and the lifted nodes $\lambda(J)$ with $b\in J$ and $\{j,i\}\subseteq S$, where $s(J)=(S,d)$.
At such a lifted node $\lambda_b\lambda_j=x_j(s(J))$, and $\rho_i-1-\bar\rho=\epsilon_i(s(J))$.
By \cref{app:PD:lem15}(iv) the equations $(i;bj)$ and $(j;bi)$ are
\begin{equation}\label{eq:PD:stepA}
\begin{aligned}
\sigma_{bj}+a\delta_1\,w_b(j,i)+\sum_{s}x_j(s)\,\epsilon_i(s)\,\Omega_{b,s}&=0,\\
\sigma_{bi}+\delta_A\,w_b(j,i)+\sum_{s}x_i(s)\,\epsilon_j(s)\,\Omega_{b,s}&=0,
\end{aligned}
\end{equation}
the sums being over the channels whose triple contains $j$ and $i$.
For the pairs $\{1,i\}$ with $i\in N_3'$ and for the pair $\{2,3\}$ no allowed triple contains the pair, the sums are empty, and \eqref{eq:PD:stepA} gives $\sigma_{bj}=\chi\,\sigma_{bi}$.
So $\sigma_{b1}=\chi\sigma_{b2}$, $\sigma_{b1}=\chi\sigma_{b3}$ and $\sigma_{b2}=\chi\sigma_{b3}$, whence $(\chi^2-\chi)\sigma_{b3}=0$.
For general $a$ this gives $\sigma_{b3}=0$, then $\sigma_{b2}=\sigma_{b1}=0$, and then $\sigma_{bi}=0$ for every $i\in N_3'$, from $\sigma_{b1}=\chi\sigma_{bi}$.
Now the second equation of \eqref{eq:PD:stepA} expresses $w_b(j,i)$ through the $\Omega_{b,s}$.
Substituting it into the first and multiplying by $-\delta_A/a$ we get
\[
\sum_s\Omega_{b,s}\Bigl(\delta_1\,x_i(s)\,\epsilon_j(s)-\frac{\delta_A}{a}\,x_j(s)\,\epsilon_i(s)\Bigr)=0
\]
for all ternary $j<i$, that is,
\begin{equation}\label{eq:PD:mixed-sums}
\sum_s\Omega_{b,s}\,\psi_s=0\qquad\text{for every binary index }b.
\end{equation}

Step B (pairs of ternary indices).
Let $S=\{p_1<p_2<p_3\}$ be a ternary triple that is not special and is not the triple of a channel used by the assignment, and let $w_S$ be the weight of its node $\nu(S,p_1)$.
This node is the only high node whose support contains $S$, and the equations $(p_1;p_2p_3)$, $(p_2;p_1p_3)$, $(p_3;p_1p_2)$ read
\[
\sigma_{p_2p_3}+\delta_Aw_S=0,\qquad\sigma_{p_1p_3}+a\delta_1w_S=0,\qquad\sigma_{p_1p_2}+a\delta_1w_S=0 .
\]
Hence $\sigma_{p_1p_2}=\sigma_{p_1p_3}=\chi\,\sigma_{p_2p_3}$.
Apply this to the triples $\{1,j,k\}$ with $\{j,k\}\subseteq N_3'$ and $\{j,k\}\ne\{2,3\}$, which are neither special nor channel triples.
It gives $\sigma_{1j}=\sigma_{1k}$ whenever $\{j,k\}\ne\{2,3\}$.
The graph on $N_3'$ with all edges except $\{2,3\}$ is connected, so all $\sigma_{1j}$ with $j\in N_3'$ equal one value $K_0$, and $\sigma_{jk}=K_0/\chi$ for all pairs $\{j,k\}\subseteq N_3'$ other than $\{2,3\}$.
The triple $\{2,4,5\}$ is neither special nor allowed, and it gives $\sigma_{24}=\chi\sigma_{45}$, that is, $K_0/\chi=K_0$.
Since $\chi\ne1$, $K_0=0$.
So $\sigma_{jk}=0$ for all pairs of ternary indices other than $\{2,3\}$.

Consider a special triple $\{2,3,j\}$ with two nodes, that is, $j=1$ or $j\ge5$, with weights $w_2$ and $w_j$ at the nodes with distinguished index $2$ and $j$.
They are the only high nodes whose support contains $\{2,3,j\}$.
The equations $(3;2j)$ and $(2;3j)$ have $\sigma_{2j}=\sigma_{3j}=0$, and by \cref{app:PD:lem15}(iv) they read
\[
a\delta_1(w_2+w_j)=0,\qquad\delta_Aw_2+a\delta_1w_j=0 .
\]
Since $\delta_A-a\delta_1=a(a^2-2a-1)/(a-1)\ne0$, both weights vanish, and the equation $(j;23)$ then gives $\sigma_{23}=0$.
For the special triple $\{2,3,4\}$, with weights $w_2,w_3,w_4$, all $\sigma$ are now zero, and the equation $(i;jk)$ with $\{i,j,k\}=\{2,3,4\}$ reads $\delta_Aw_i+a\delta_1(w_j+w_k)=0$.
The matrix of this system has $\delta_A$ on the diagonal and $a\delta_1$ elsewhere, and its determinant is
\[
(\delta_A-a\delta_1)^2(\delta_A+2a\delta_1),\qquad\delta_A+2a\delta_1=-\frac{a(2a^2-a-2)}{a-1},
\]
which is a nonzero rational function.
So all weights of special triples vanish.

Step C (channel totals).
Now $\sigma_{jk}=0$ for all pairs of ternary indices.
Let $S=\{p_1<p_2<p_3\}$ be a ternary triple that is not special, with $w_S$ as in Step B, and put $\Omega'_2=\Omega_{(S,p_2)}$ and $\Omega'_3=\Omega_{(S,p_3)}$, which are zero if $S$ is not allowed.
The high nodes whose support contains $S$ are $\nu(S,p_1)$ and the lifted nodes of the two channels of $S$.
Reading off $\nu_j\nu_k$ and the local terms from \cref{app:PD:lem15}(iv) and from the coordinates of the lifted nodes, the equations $(p_1;p_2p_3)$, $(p_2;p_1p_3)$, $(p_3;p_1p_2)$ become
\[
\begin{pmatrix}
\delta_A&a\epsilon_1&a\epsilon_1\\
a\delta_1&\epsilon_A&a\epsilon_1\\
a\delta_1&a\epsilon_1&\epsilon_A
\end{pmatrix}
\begin{pmatrix}w_S\\ \Omega'_2\\ \Omega'_3\end{pmatrix}=0 .
\]
The determinant of the matrix is
\[
-\frac{(7a^4+a^3-25a^2+21a-12)(14a^5-11a^4-77a^3+65a^2+41a-24)}{(a-1)^3},
\]
and both factors of the numerator have coprime integer coefficients.
So for general $a$ we get $w_S=0$ and $\Omega_s=0$ for every channel $s$.

Step D (the lifted nodes and the remaining triple nodes).
By \eqref{eq:PD:mixed-sums} and Step C,
\[
\sum_J w(\lambda(J))\bigl(\mathbf 1_J\otimes\psi_{s(J)}\oplus e_{s(J)}\bigr)=0,
\]
because the component of the first part at the binary index $b$ is $\sum_{J\ni b}w(\lambda(J))\psi_{s(J)}=\sum_s\Omega_{b,s}\psi_s$, and the second part is $\sum_s\Omega_se_s$.
By \cref{app:PD:lem20} the vectors \eqref{eq:PD:combined-columns} are linearly independent over $K$.
Some minor of maximal size of the matrix they form is a nonzero rational function of $a$, so they remain independent for general $a\in k$, and all $w(\lambda(J))$ vanish.
Then \eqref{eq:PD:stepA} gives $w_b(j,i)=0$ for all $b$ and $j<i$.
Finally, for a pair $\{b,b'\}$ of binary indices and a ternary index $j$, let $z(b,b';j)$ be the weight of $\nu(\{b,b',j\},j)$.
The equation $(i;bb')$ reads $\delta_Az(b,b';i)+a\sum_tz(b,b';t)=0$, and as at the end of the proof of \cref{app:PD:prop6} all $z(b,b';i)$ vanish for general $a$.
All high nodes have now weight zero.
\end{proof}

\begin{proof}[Proof of \cref{app:PD:row}]
Let $k$ be an algebraically closed field of any characteristic.
If $c\le2$ we use configuration (I), if $c=3$ configuration (II), and if $c\ge4$ configuration (III) with a channel assignment as in \cref{app:PD:lem20}.
We take $a\in k$ outside the finitely many values excluded in \cref{app:PD:lem14,app:PD:lem16,app:PD:lem17} and \cref{app:PD:prop5,app:PD:prop6,app:PD:prop7}, and different from $0$, $1$ and $-1$.
By \cref{app:PD:prop4} the nodes satisfy the incidence equations of the affine relations \eqref{eq:PD:grid-relations}, and the evaluation matrix is invertible.
By \cref{app:PD:prop5,app:PD:prop6,app:PD:prop7} and \cref{app:PD:lem12} the Jacobian matrix of the incidence equations, with respect to the coordinates of the nodes and the coefficients of the lower terms, has rank $n(e+1)=n(c+l)$.
So the configuration is a witness over $k$ in the sense of \cref{app:PD:def2}, for the pivot data $(N_2,\mathcal O)$ of this subsection.
Such a witness exists in every characteristic.
\Cref{app:PD:prop2} shows that the normalized law has rate $n$ over $U$ and that all normalized laws over algebraically closed fields are smoothable, and \cref{app:PD:prop1} gives (i) and (ii).
\end{proof}

\begin{remark}\label{app:PD:rem1}
We explain the range of $c$ in \cref{app:PD:row} for $c\ge4$.

Firstly, \eqref{eq:PD:capacity} holds whenever $r\ge7$ and $4\le c\le2r-3$, that is, $3c\le2e-3$.
Let $f(c)=m_{\mathrm{ch}}+(c-1)m_{\mathrm{pr}}-\binom c3$.
Its second difference in $c$ is $-c<0$, since the second difference of $\binom c3$ is $c$, so $f$ is concave.
Moreover
\[
f(4)=\frac{(r-4)(r+1)(2r+3)}{6}>0,\qquad f(2r-3)=(r-6)(r-2)>0
\]
for $r\ge7$, as one checks by expanding the binomial coefficients.
So $f(c)\ge0$ for $4\le c\le2r-3$.
For example, for $r=7$ the inequality \eqref{eq:PD:capacity} reads $\binom c3\le30+14(c-1)$; it holds for $c\le11=2r-3$ and fails for $c=12$.

Secondly, the method cannot reach much further.
In \cref{app:PD:lem12} the incidence differential is onto only if the number of free coefficients of the lower terms is at least the number $n$ of nodes, since these coefficients are all that remains after the coordinate equations have been solved for the variations of the nodes.
This number is $c(e+1)+(r+1)(1+e+D_e)$, and on the further row $n=D_e+C_e-ce$.
If $c$ and $e$ grow with $c/e\to\gamma$, the first number is $(1-\gamma)e^3/2+O(e^2)$ and the second is $e^3/6+O(e^2)$, so the condition requires $\gamma\le2/3$.
The range $c\le2r-3$ reaches this limit asymptotically.
This count concerns the differential of this particular construction.
It is not an obstruction to smoothability, or to the rate of multiplication, for larger $c$.
\end{remark}

\subsection{The supplementary triples}\label{sec:app:PD:triples}

Below the two rows treated so far there are, for small embedding dimension, further types $(1,e,D_e-c,g)$ for which the method of \cref{sec:app:PD:incidence} works, but with witnesses that were found and checked by computation.
For these types the cubic relations are not prescribed in advance.
One takes points on $c$ quadrics, reads off the cubic relations of the points from the evaluation matrix, and asks that the leading cubic relations move in all directions when the points and the lower terms of the quadrics move.
This is the point-kernel criterion of \cref{loc:S08:upper}, with quadrics added; for $c=0$ the matrix below is the matrix \eqref{eq:src:15.2}.
\Cref{app:PD:lem21} shows that the criterion produces witnesses in the sense of \cref{app:PD:def2}, and \cref{app:PD:triples} lists the triples $(e,c,g)$ with their certificates.

Fix $(e,c,g)$ with $1\le c\le e$ and $1\le g\le M$, put $l=M-g$ and $N_2=\{1,\dots,c\}$, and choose a set $\mathcal B_3$ of $g$ admissible cubic monomials.
The other $l$ admissible cubics form the set $\mathcal O$, and $(N_2,\mathcal O)$ are pivot data.
We write $\mathcal L$ for the set of the monomials of degree at most two whose exponents at the indices of $N_2$ are at most one; so $\mathcal L$ has $L_0=1+e+D_e-c$ elements, and $\mathcal B=\mathcal L\cup\mathcal B_3$.

Let $k$ be a field.
We consider data of the following kind: leading quadrics $Q_i=x_i^2-\sum_{m\in\mathcal N}q_{i,m}m$ over $k$ for $i\in N_2$ at which the determinant $\Delta$ is not zero, lower terms $D_i$ of degree at most one, and points $z_1,\dots,z_n\in k^e$ with
\begin{enumerate}[label=(\alph*)]
\item $G_i(z_a)=Q_i(z_a)+D_i(z_a)=0$ for all $i\in N_2$ and all $a$;
\item for every $a$ the square matrix $\Gamma_a=(\partial_{i'}G_i(z_a))_{i,i'\in N_2}$ of size $c$ is invertible;
\item the evaluation matrix $E$ of $\mathcal B$ at the points is invertible.
\end{enumerate}
Let $E_{\mathcal O}$ be the matrix of the values of the omitted cubics at the points, put $T=E^{-1}E_{\mathcal O}$, with rows indexed by $\mathcal B$ and columns by $\mathcal O$, and for $o\in\mathcal O$ put
\[
F_o=o-\sum_{m\in\mathcal B}T_{m,o}\,m .
\]
By the definition of $T$ the polynomial $F_o$ vanishes at all the points.
We consider two kinds of directions in $k^{ne}$, the space of the variations $(\theta_{a,i})$ of the coordinates of the points.
For a point $a$ and an index $i\notin N_2$, the free direction $(a,i)$ has $\theta_{a,i}=1$, has $(\theta_{a,i'})_{i'\in N_2}=-\Gamma_a^{-1}(\partial_iG_{i''}(z_a))_{i''\in N_2}$, and is zero at all other entries.
For $i\in N_2$ and a monomial $h$ of degree at most one, the lower direction $(i,h)$ has $(\theta_{a,i'})_{i'\in N_2}=-h(z_a)\,\Gamma_a^{-1}\mathbf e_i$ for every $a$, and is zero at the coordinates outside $N_2$.
The first kind moves one free coordinate of one point, and the second changes the coefficient of $h$ in $D_i$; in both cases the coordinates in $N_2$ are adjusted to first order so that the quadrics still vanish at the points.
The relative Jacobian $\mathcal J$ is the matrix with $gl$ rows, indexed by the pairs $(o,k)$ with $o\in\mathcal O$ and $k\in\mathcal B_3$, and with one column for each direction $\theta$, with the entry
\begin{equation}\label{eq:PD:relative}
\mathcal J_{(o,k),\theta}=\sum_{a=1}^{n}(E^{-1})_{k,a}\sum_{i=1}^{e}\partial_iF_o(z_a)\,\theta_{a,i},
\end{equation}
where the coefficients of $F_o$ are kept constant in the derivative.
As in \cref{loc:S08:upper}, this is the derivative of the coefficient $T_{k,o}$ of the normalized leading cubic relation along the direction $\theta$.
When the quadrics are $x_i^2-x_i$ and the coordinates of the points in $N_2$ are $0$ or $1$, the matrix $\Gamma_a$ is diagonal with entries $2z_{a,i}-1=\pm1$.
Then a free direction moves one coordinate only, and the column of the lower direction $(i,h)$ is $\sum_a(E^{-1})_{k,a}\,\partial_iF_o(z_a)\,(1-2z_{a,i})\,h(z_a)$.

\begin{lemma}\label{app:PD:lem21}
Suppose that the data above satisfy (a), (b), (c), and that $\mathcal J$ has rank $gl$.
Put $R_o=o-\sum_{m\in\mathcal B_3}T_{m,o}m$ and $D_o=F_o-R_o$ for $o\in\mathcal O$, and let $U\to k$ send $q_{i,m}$ to $q_{i,m}$, $r_{o,m}$ to $T_{m,o}$, and $\tau_{i,m}$ to $0$.
Then the homomorphism $U\to k$, the points $z_a$ and the lower terms $D_i$, $D_o$ form a witness over $k$ in the sense of \cref{app:PD:def2}, for the pivot data $(N_2,\mathcal O)$.
\end{lemma}

\begin{proof}
The homomorphism is defined since $\Delta\ne0$.
The lower term $D_o=-\sum_{m\in\mathcal L}T_{m,o}m$ has degree at most two, and $G_o=R_o+D_o=F_o$.
The incidence equations hold by (a) and because $F_o$ vanishes at the points, and the evaluation matrix is invertible by (c).
It remains to show that the Jacobian matrix of the incidence equations with respect to all variables $\mathbf y$ has rank $n(c+l)$.

The differential of the incidence equations is the linear map that sends a variation $(\vartheta,\delta D_i,\delta D_o)$ of the points and of the lower terms to the values
\[
\sum_{i'}\partial_{i'}G_i(z_a)\,\vartheta_{a,i'}+\delta D_i(z_a),\qquad\sum_{i'}\partial_{i'}F_o(z_a)\,\vartheta_{a,i'}+\delta D_o(z_a),
\]
for all $i\in N_2$, $o\in\mathcal O$ and points $a$.
We show that it is onto.
Given target values $\sigma_{i,a}$ for the first group, the variation with $\delta D=0$ and $(\vartheta_{a,i'})_{i'\in N_2}=\Gamma_a^{-1}(\sigma_{i,a})_i$, zero elsewhere, reaches them.
So it suffices to show that the second group of values takes all values on the variations for which the first group vanishes.
For a fixed choice of the variations of the free coordinates and of the $D_i$, condition (b) determines the variations of the coordinates in $N_2$ for which the first group vanishes.
So these variations are the combinations of the free and the lower directions, together with arbitrary $\delta D_o$.
Fix $o$ and apply $E^{-1}$ to the vector of the values of the second group at the $n$ points.
The part coming from $\delta D_o$ is $E^{-1}(\delta D_o(z_a))_a$.
For $m\in\mathcal L$ the vector $(m(z_a))_a$ is the column of $E$ at $m$, and for $i\in N_2$ the values of $x_i^2$ at the points are those of $\sum_{m\in\mathcal N}q_{i,m}m-D_i$, a combination of monomials of $\mathcal L$, by (a).
So as $\delta D_o$ runs over the polynomials of degree at most two, this part runs over the vectors supported on the positions of $\mathcal L$.
The part coming from a direction $\theta$ has, at the position of $k\in\mathcal B_3$, the entry $\mathcal J_{(o,k),\theta}$.
The variations $\delta D_o$ are independent for different $o$, while $\theta$ is common to all $o$.
Hence the second group takes all values if and only if the directions $\theta$ give all vectors $(\mathcal J_{(o,k),\theta})_{(o,k)}$, that is, if and only if $\mathcal J$ has rank $gl$.
\end{proof}

\begin{theorem}\label{app:PD:triples}
For each of the $35$ triples $(e,c,g)$ of \cref{tab:PD:triples} the following holds.
\begin{enumerate}[label=(\roman*)]
\item Over every nonzero commutative ring, every structural law of type $(1,e,D_e-c,g)$ with onto quadratic product and independent consequences has optimal multiplication rate, with arbitrary top corrections and arbitrary rank of the cubic map.
\item Every such law over a field is geometrically smoothable.
\end{enumerate}
\end{theorem}

\begin{table}[ht]
\centering
\caption{The supplementary triples $(e,c,g)$ of \cref{app:PD:triples}. Here $l=M-g$ is the number of omitted cubics, $n$ is the length, $gl$ is the number of rows of the relative Jacobian, and the last column lists the primes dividing the greatest common divisor of the two bad integers of the certificate. For each of these primes the certificate contains a witness over $\F_{16}$ if $p=2$, over $\F_{27}$ if $p=3$, over $\F_{25}$ if $p=5$, and over $\F_p$ if $p\ge7$.}\label{tab:PD:triples}
\begin{tabular}{@{}cccccl@{\qquad}cccccl@{}}
\toprule
$(e,c,g)$&$l$&$n$&$gl$&&primes&$(e,c,g)$&$l$&$n$&$gl$&&primes\\
\midrule
$(3,1,3)$&4&12&12&&2, 3&$(5,1,3)$&27&23&81&&2, 3, 13, 29\\
$(3,1,4)$&3&13&12&&2, 3, 5&$(5,1,23)$&7&43&161&&2, 3\\
$(4,1,3)$&13&17&39&&2, 3, 5&$(5,1,24)$&6&44&144&&2, 3\\
$(4,1,4)$&12&18&48&&2, 3&$(5,1,25)$&5&45&125&&2, 3, 5, 7, 23\\
$(4,1,5)$&11&19&55&&2, 3&$(5,2,3)$&22&22&66&&2, 3, 11\\
$(4,1,8)$&8&22&64&&2, 3, 7&$(5,2,19)$&6&38&114&&2, 3\\
$(4,1,9)$&7&23&63&&2, 3, 5&$(5,2,20)$&5&39&100&&2, 3, 11\\
$(4,1,10)$&6&24&60&&2, 3, 7, 17&$(5,2,21)$&4&40&84&&2, 3, 5, 7\\
$(4,1,11)$&5&25&55&&2, 3, 5, 13, 191&$(5,3,3)$&17&21&51&&2, 3\\
$(4,1,12)$&4&26&48&&2, 3, 7, 11, 17&$(5,3,15)$&5&33&75&&2, 3, 5, 7\\
$(4,2,3)$&9&16&27&&2, 3, 5, 7&$(5,3,16)$&4&34&64&&2, 3\\
$(4,2,6)$&6&19&36&&2, 3, 7&$(5,3,17)$&3&35&51&&2, 3, 5, 7, 23\\
$(4,2,7)$&5&20&35&&2, 3, 5&$(5,4,3)$&12&20&36&&2, 3\\
$(4,2,9)$&3&22&27&&2, 3, 5, 11&$(5,5,3)$&7&19&21&&2\\
$(4,3,3)$&5&15&15&&2, 3&$(6,1,3)$&47&30&141&&2, 3\\
$(4,3,6)$&2&18&12&&2, 3&$(6,2,3)$&41&29&123&&2, 3\\
$(4,4,3)$&1&14&3&&2&$(7,1,3)$&74&38&222&&2, 3, 5\\
&&&&&&$(8,1,3)$&109&47&327&&2, 3\\
\bottomrule
\end{tabular}
\end{table}

\begin{proof}
By \cref{app:PD:prop1,app:PD:prop2} it suffices to find, for the pivot data $(N_2,\mathcal O)$ given by the certificate and in each characteristic, a witness over a field of that characteristic.
By \cref{app:PD:lem21} it suffices to find data satisfying (a), (b), (c) at which $\mathcal J$ has rank $gl$.
The certificate of the triple supplies them, as follows.

The certificate fixes the set $\mathcal B_3$.
It contains two lists of $n$ points with integer coordinates whose coordinates in $N_2$ are $0$ or $1$; the quadrics are $x_i^2-x_i$, so that $q=0$, $D_i=-x_i$, $\Delta=1$ and $\det\Gamma_a=\pm1$.
For each list it records the following.
\begin{enumerate}[label=(\alph*)]
\setcounter{enumi}{3}
\item A nonzero integer $d$ such that $EW=d\,I$ for an integer matrix $W$.
Since $\det(E)\det(W)=d^{\,n}$, the matrix $E$ is invertible modulo every prime that does not divide $d$.
\item The integer matrix $N=d^2\mathcal J$.
Its entries are integers, because $d\,E^{-1}=W$ and $d\,\partial_iF_o=d\,\partial_io-\sum_{m\in\mathcal B}(WE_{\mathcal O})_{m,o}\,\partial_im$ have integer entries; for the lower directions the factor $1-2z_{a,i}$ is an integer.
\item A set of $gl$ columns of $N$.
From the square submatrix formed by them the greatest common divisor of each row, and then of each column, is removed; $s$ is the product of the removed divisors, and $v$ is the determinant of the reduced matrix, computed exactly.
\item The bad integer $\beta=\abs{d\,s\,v}$, which is not zero.
\end{enumerate}
The selected minor of $N$ equals $\pm s\,v$.
Let $p$ be a prime that does not divide $\beta$.
Reducing the points modulo $p$ we obtain data over $\F_p$ that satisfy (a), (b), (c), and the reduction of $N$ is $d^2$ times the relative Jacobian of the reduced data, because $W/d$ reduces to the inverse of the reduced evaluation matrix.
The reduction of the selected minor is not zero, so the reduced relative Jacobian has rank $gl$.
The same argument over $\Q$ covers characteristic zero.
So the integer lists give witnesses in characteristic zero and in every characteristic $p$ that does not divide both bad integers, that is, that does not divide their greatest common divisor.
The certificate records this greatest common divisor together with its factorization into primes, which is checked by multiplying out and by testing the factors for primality.
The prime factors are listed in \cref{tab:PD:triples}.
For each of them the certificate contains a further list of points with coordinates in the field named in the table, the quadrics used, and a set of $gl$ columns of $\mathcal J$; the rank $gl$ of this submatrix is computed by exact elimination in the field.
For $p\ge7$ the field is $\F_p$, and for $p=2,3,5$ it is given by the irreducible polynomials $X^4+X+1$, $X^3+2X+1$ and $X^2+2$ over $\F_p$; the program that does the arithmetic checks that every nonzero element has an inverse.
In all cases except one the quadrics are again $x_i^2-x_i$.
The exception is the triple $(5,5,3)$ in characteristic two, described in \cref{app:PD:rem3}, where condition (b) and the inequality $\Delta\ne0$ are checked as part of the certificate.
So witnesses exist in every characteristic.
\end{proof}

\begin{remark}\label{app:PD:rem2}
The certificates are the files \texttt{continuation\_round46\_cert\_$e$\_$c$\_$g$.json} in the directory \texttt{29\_round45\_47\_point\_kernel\_sources} of the source package, one for each triple of \cref{tab:PD:triples}.
Each file contains the triple, the indices of the selected cubics in the list of the monomials of degree at most three with exponent at most one at the indices of $N_2$, ordered by degree and then lexicographically, the number $gl$, the two integer lists with the data (d) to (g) of the proof, the greatest common divisor with its factorization, and one record for each prime factor, giving the prime, the defining polynomial of the field or none for a prime field, the points, and the selected columns.
The columns of $N$ are ordered as follows: first the free directions $(a,i)$, by point and then by coordinate, and then, for each $i\in N_2$, the lower directions $(i,h)$ with $h=1,x_1,\dots,x_e$.
The programs of the same directory recompute every entry from the points, verify $EW=dI$, recompute the contents and the determinants with exact integer arithmetic, check the factorization, and recompute the ranks over the finite fields.
A separate program checks the full rank of the matrix of the incidence equations of \cref{app:PD:def2} itself, with the variations of the lower terms of the cubic relations as additional columns, using derivatives computed independently.
The certificates establish, for each of the $35$ triples separately, the existence of a witness in every characteristic, and through \cref{app:PD:triples} the statements (i) and (ii).
They say nothing about other triples, they give no statement that is uniform in $e$, and they concern laws with onto quadratic product and independent consequences only.
The point lists were found by a random search, but no step of the proof relies on sampling: every determinant and every rank used above is computed exactly.
\end{remark}

\begin{remark}\label{app:PD:rem3}
For the triple $(5,5,3)$ in characteristic two the points with coordinates $0$ and $1$ do not give a witness, and the certificate uses a triangular system over $\F_{16}=\F_2[\alpha]/(\alpha^4+\alpha+1)$.
Let $\omega=\alpha^2+\alpha$, an element of the subfield $\F_4$ with $\omega^2=\omega+1$.
The quadrics are $x_i^2+x_i$ for $1\le i\le4$ and
\[
x_5^2+x_5+\omega^2x_1+\omega x_2+\omega^2x_4+\omega^2x_1x_2+\omega x_1x_3+x_1x_4+\omega^2x_2x_4+x_3x_4 .
\]
For each of the $16$ assignments of $0$ and $1$ to $x_1,\dots,x_4$ the last quadric has two roots $x_5\in\F_{16}$, and the $19$ points of the certificate are chosen among these $32$ points.
The matrix $\Gamma_a$ is triangular with ones on the diagonal, since $2x_5-1=1$ in characteristic two.
The leading quadrics have the squares $x_i^2$ as pivots, and the matrix of the coefficients of their $25$ cubic multiples at the consequence pivots is triangular with ones on the diagonal, so $\Delta=1$.
The relative Jacobian is computed with the full matrices $\Gamma_a^{-1}$, as in \eqref{eq:PD:relative}, and the certificate gives a minor of size $gl=21$ of rank $21$ over $\F_{16}$.
\end{remark}

\section{The upper interval of the phase diagram: complete proofs}\label{sec:app:PE}

This appendix completes the proof of the positive statements of \cref{src:15.5} in the two rows $g=C_e-e-2$ and $g=C_e-e-3$, the second and the third extra cubic row.
The rows with $g\ge C_e-e-1$ are cases of \cref{src:15.4}, as explained in \cref{loc:S08:upper}, and they are not treated here.
We follow the plan of \cref{loc:S08:upper} and keep its notation.

The proof has one criterion and one induction.
The criterion asks for a configuration of points at which the point-kernel matrix \eqref{eq:src:15.2} is onto.
The induction passes from embedding dimension $s$ to $s+1$.
It reduces the criterion in dimension $s+1$ to the criterion in dimension $s$ and to the statement that a matrix attached to the new points has full rank.
This matrix has a number of rows that grows like $s^2$, and for the explicit configurations used later it is reduced further to blocks of bounded size.

The appendix has five parts.
\Cref{sec:app:PE1} derives the statements about structural laws from the criterion, proves the induction step, and gives the finitely many configurations, verified by exact computation, with which the induction starts.
\Cref{sec:app:PE2} proves the criterion on the second extra cubic row in every characteristic.
\Cref{sec:app:PE3} treats the third row in characteristic zero and, in positive characteristic, the three separable cyclic constructions.
\Cref{sec:app:PE4} contains the construction with an appended coordinate, which is used when the old embedding dimension is divisible by the characteristic.
\Cref{sec:app:PE5} contains the certificates that the determinants of the preceding parts have no common root, and the treatment of the primes through $89$.

\subsection{The criterion, the induction step and the starting configurations}\label{sec:app:PE1}

This part supplies three things that \cref{loc:S08:upper} uses and does not prove.
The first is the passage from the criterion to all structural laws with onto quadratic product, with any top corrections and any rank of the cubic map.
This is \cref{app:PE1:corrections}.
The second is the induction step from embedding dimension $s$ to $s+1$, \cref{app:PE1:induction}, together with the list of the columns of the matrix to which it reduces the criterion.
The third is the list of the configurations at which the criterion holds in every characteristic, \cref{app:PE1:start}.
These configurations are verified by exact computation, and \cref{sec:app:PE1:certificates} says what is computed and what the computations prove.
Between the induction step and the certificates, \cref{sec:app:PE1:families} writes out three explicit choices of the two layers of new points.
They are the choices used in the certificates.

\subsubsection{The criterion in a form that does not depend on bases}\label{sec:app:PE1:criterion}

We keep the notation of \cref{loc:S08:upper}.
The embedding dimension is $e\ge1$, the top dimension is $g$ with $1\le g\le C_e$, and
\[
L_0=1+e+D_e,\qquad l=C_e-g,\qquad n=L_0+g .
\]
Throughout, $K$ is an algebraically closed field of any characteristic.
We write $K[x]=K[x_1,\dots,x_e]$, we write $K[x]_{\le d}$ for the space of polynomials of degree at most $d$, and $K[x]_d$ for the space of forms of degree $d$.
The leading form of a polynomial of degree at most three is its part of degree three, which may be zero.

In \cref{loc:S08:upper} the criterion is stated for the relations $F_1,\dots,F_l$, which are normalized with respect to a chosen set of selected cubics.
In the induction step the relations of the new configuration are not normalized.
We therefore put the criterion in a form that refers neither to a basis of the relations nor to the selected cubics.

\begin{definition}\label{app:PE1:def1}
A configuration is an $n$-tuple $X=(x_1,\dots,x_n)$ of points of $K^e$.
A choice of selected cubics is a set $\mathcal B_3$ of $g$ cubic monomials.
With it come the evaluation basis $\mathcal B$, which consists of the lower monomials and of $\mathcal B_3$, the set $\mathcal O$ of the $l$ omitted cubics, and the matrices $E_{\mathcal B}(X)$ and $E_{\mathcal O}(X)$ of \cref{loc:S08:upper}.
The relation space $R(X)$ of a configuration is the space of all polynomials of degree at most three that vanish at $x_1,\dots,x_n$.
For a basis $P=(P_1,\dots,P_r)$ of $R(X)$, the evaluation map of $X$ and $P$ is the linear map
\begin{equation}\label{eq:PE1:eval}
\varepsilon_{X,P}\colon (K^e)^n\oplus\bigl(K[x]_{\le2}\bigr)^r\longrightarrow (K^n)^r,\qquad
(\delta,q)\longmapsto\Bigl(\,\sum_{i=1}^{e}\partial_iP_j(x_a)\,\delta_{a,i}+q_j(x_a)\Bigr)_{j,a}.
\end{equation}
Here $\delta=(\delta_{a,i})$ is a variation of the points and $q=(q_1,\dots,q_r)$ is a variation of the terms of degree at most two of the relations.
The component with index $(j,a)$ is the resulting change, to first order, of the value of $P_j$ at $x_a$.
\end{definition}

If $E_{\mathcal B}(X)$ is invertible for some choice of selected cubics, the points of $X$ are distinct, because two equal points give two equal rows.

\begin{lemma}\label{app:PE1:lem1}
Let $X$ be a configuration such that $E_{\mathcal B}(X)$ is invertible for some choice $\mathcal B_3$ of selected cubics.
\begin{enumerate}[label=(\roman*)]
\item The space $R(X)$ has dimension $l$, and the relations $F_1,\dots,F_l$ of \cref{loc:S08:upper} form a basis of it.
The leading forms of any basis of $R(X)$ are linearly independent.
\item If $P$ and $P'$ are two bases of $R(X)$, then $\varepsilon_{X,P}$ is onto if and only if $\varepsilon_{X,P'}$ is onto.
\item For the basis $F=(F_1,\dots,F_l)$, the map $\varepsilon_{X,F}$ is onto if and only if the point-kernel matrix $J$ of \eqref{eq:src:15.2} is onto.
\end{enumerate}
\end{lemma}

\begin{proof}
(i) Let $f$ be a polynomial of degree at most three that vanishes at the points, and let $d_j$ be the coefficient in $f$ of the omitted cubic $m_j$.
The polynomial $f-\sum_jd_jF_j$ is a combination of the monomials of $\mathcal B$, and it vanishes at the points.
Its coefficient vector lies in the kernel of $E_{\mathcal B}(X)$, so it is zero, and $f=\sum_jd_jF_j$.
The $F_j$ are linearly independent, since $F_j$ contains the omitted cubic $m_j$ and no other omitted cubic.
For the same reason their leading forms $m_j-\sum_kT_{kj}m_k$ are linearly independent.
A second basis of $R(X)$ is obtained from $F$ by an invertible matrix, and its leading forms are obtained from those of $F$ by the same matrix.

(ii) Write $P'_i=\sum_jG_{ij}P_j$ with an invertible matrix $G$.
For a variation $q'$ of the lower terms of $P'$ put $q_j=\sum_i(G^{-1})_{ji}\,q'_i$, so that $q'_i=\sum_jG_{ij}q_j$.
Then
\[
\sum_{i'}\partial_{i'}P'_i(x_a)\,\delta_{a,i'}+q'_i(x_a)=\sum_jG_{ij}\Bigl(\sum_{i'}\partial_{i'}P_j(x_a)\,\delta_{a,i'}+q_j(x_a)\Bigr).
\]
So $\varepsilon_{X,P'}$ is the composition of the bijection $(\delta,q')\mapsto(\delta,q)$ of the source, of $\varepsilon_{X,P}$, and of the automorphism of the target given by $G$.

(iii) The evaluation rows of \cref{loc:S08:upper} are the components of $\varepsilon_{X,F}(\delta,q)$ for $\delta=(\delta x_{a,i})$ and $q_j=-\sum_m\delta T_{mj}\,m$, the sum being over the lower monomials.
It is shown there, by multiplying the block of rows of each $F_j$ by $E^{-1}$, that these rows are onto if and only if $J$ is onto.
\end{proof}

\begin{definition}\label{app:PE1:def2}
We say that the criterion holds at a configuration $X$ if $E_{\mathcal B}(X)$ is invertible for some choice of selected cubics and $\varepsilon_{X,P}$ is onto for one basis $P$ of $R(X)$, hence for every basis.
We say that the criterion holds over $K$, for the pair $(e,g)$, if it holds at some configuration in $K^e$.
For $g=C_e-e-k$ this is the statement $\mathcal P_{e,k}$ of \cref{loc:S08:upper}, and in this case we say that $\mathcal P_{e,k}$ holds over $K$.
\end{definition}

By \cref{app:PE1:lem1} the criterion holds at $X$ if and only if, for some choice of selected cubics, $E_{\mathcal B}(X)$ is invertible and $J$ is onto.
This is the criterion of \cref{loc:S08:upper}.
The next lemma shows that the choice of the selected cubics does not matter, and that the criterion is a property of the characteristic.
The first point is needed for the descent to $\Z$, where one set of selected cubics has to serve in all characteristics.

\begin{lemma}\label{app:PE1:lem2}
Fix $e$ and $g$.
\begin{enumerate}[label=(\roman*)]
\item For every choice $\mathcal B_3$ of selected cubics, the set $\mathcal C_{\mathcal B}$ of configurations at which $E_{\mathcal B}$ is invertible and $J$ is onto is a Zariski open subset of $(K^e)^n$.
\item If the criterion holds over $K$, then $\mathcal C_{\mathcal B}$ is not empty for every choice of selected cubics.
\item Whether the criterion holds over $K$ depends only on the characteristic of $K$.
\end{enumerate}
\end{lemma}

\begin{proof}
(i) The set $\mathcal U_{\mathcal B}$ where $\det E_{\mathcal B}\ne0$ is open.
On it the entries of $E^{-1}$, of $T=E^{-1}E_{\mathcal O}$ and of $J$ are regular functions, and $J$ is onto where one of its minors of size $gl$ does not vanish.

(ii) The set $\mathcal U_{\mathcal B}$ is not empty.
Indeed the monomials of $\mathcal B$ are linearly independent as functions on $K^e$, because $K$ is infinite.
So the vectors $(m(x))_{m\in\mathcal B}$, for $x\in K^e$, are not all contained in a hyperplane, and $n$ of them form a basis.
Now suppose that the criterion holds at some configuration, with respect to a choice $\mathcal B'_3$.
Then $\mathcal C_{\mathcal B'}$ and $\mathcal U_{\mathcal B}$ are nonempty open subsets of the irreducible space $(K^e)^n$, so they have a common point $X$.
At $X$ the criterion holds, and $E_{\mathcal B}(X)$ is invertible.
By \cref{app:PE1:lem1}, applied to $\mathcal B$, the matrix $J$ formed with $\mathcal B$ is onto at $X$.
So $X\in\mathcal C_{\mathcal B}$.

(iii) Let $F_0$ be the prime field of $K$ and fix $\mathcal B_3$.
The determinant of $E_{\mathcal B}$ is a polynomial in the coordinates $x_{a,i}$ with coefficients in $F_0$.
Each entry of $J$ is such a polynomial divided by $(\det E_{\mathcal B})^2$.
Hence each minor of $J$ of size $gl$, multiplied by a power of $\det E_{\mathcal B}$, is a polynomial $N$ with coefficients in $F_0$, and $\mathcal C_{\mathcal B}$ is the set where one of the products $N\det E_{\mathcal B}$ does not vanish.
A nonzero polynomial with coefficients in $F_0$ has a point in $K^{ne}$ where it does not vanish, since $K$ is infinite.
So $\mathcal C_{\mathcal B}$ is not empty if and only if one of the products $N\det E_{\mathcal B}$ is a nonzero polynomial over $F_0$.
This condition does not involve $K$.
With (ii) this proves the claim.
\end{proof}

We may therefore say that the criterion, or the statement $\mathcal P_{e,k}$, holds in characteristic zero or in characteristic $p$.

The induction step needs relations with prescribed leading forms.
The criterion provides them, in the following sense.

\begin{lemma}\label{app:PE1:lem3}
Suppose that the criterion holds over $K$ for $(e,g)$, and fix a choice $\mathcal B_3$ of selected cubics.
\begin{enumerate}[label=(\roman*)]
\item The map $\Theta\colon\mathcal C_{\mathcal B}\to K^{g\times l}$ that sends a configuration to its normalized leading relations, the bottom $g$ rows of $T$, has dense image.
\item Let $\Omega$ be a nonempty Zariski open subset of the space $(K[x]_3)^l$ of $l$-tuples of cubic forms.
Then there are a configuration $X$ at which the criterion holds and a basis $P_1,\dots,P_l$ of $R(X)$ whose leading forms $(H_1,\dots,H_l)$ lie in $\Omega$.
\end{enumerate}
\end{lemma}

\begin{proof}
(i) By \cref{app:PE1:lem2} the set $\mathcal C_{\mathcal B}$ is a nonempty open subset of $\mathcal U_{\mathcal B}$.
It is shown in \cref{loc:S08:upper} that, when $J$ is onto at one configuration, the coefficient ring map from the polynomial ring $K[T_{kj}]$ to the coordinate ring of $\mathcal U_{\mathcal B}$ is injective.
This says that $\Theta$ has dense image on $\mathcal U_{\mathcal B}$.
The open subset $\mathcal C_{\mathcal B}$ is dense in the irreducible variety $\mathcal U_{\mathcal B}$, and $\Theta$ is continuous, so the closure of $\Theta(\mathcal C_{\mathcal B})$ contains $\Theta(\mathcal U_{\mathcal B})$ and is all of $K^{g\times l}$.

(ii) For a matrix $T\in K^{g\times l}$, with rows indexed by the selected cubics $m_k$ and columns by the omitted cubics $m_j$, put $f_j(T)=m_j-\sum_kT_{kj}m_k$.
Consider the map
\[
\Psi\colon K^{g\times l}\times\GL_l(K)\longrightarrow(K[x]_3)^l,\qquad (T,G)\longmapsto\Bigl(\sum_jG_{ij}\,f_j(T)\Bigr)_{i}.
\]
The coefficient of the omitted cubic $m_{j}$ in the $i$th form is $G_{ij}$.
So $\Psi$ is a bijection onto the open set $\mathcal O'$ of the tuples whose matrix of coefficients on the omitted cubics is invertible: from a tuple in $\mathcal O'$ one reads off $G$, then the forms $f_j(T)$, then $T$.
The inverse map is regular.
By (i) the map $(X,G)\mapsto\Psi(\Theta(X),G)$ from $\mathcal C_{\mathcal B}\times\GL_l(K)$ to $\mathcal O'$ has dense image.
The set $\Omega\cap\mathcal O'$ is a nonempty open subset of $\mathcal O'$, because the space of tuples is irreducible.
So there are $X\in\mathcal C_{\mathcal B}$ and $G$ with $\Psi(\Theta(X),G)\in\Omega$.
Put $P_i=\sum_jG_{ij}F_j$, where the $F_j$ are the normalized relations of $X$.
This is a basis of $R(X)$.
The leading form of $F_j$ is $f_j(\Theta(X))$, so the leading forms of the $P_i$ are the components of $\Psi(\Theta(X),G)$.
\end{proof}

\subsubsection{Top corrections and cubic maps of arbitrary rank}\label{sec:app:PE1:corrections}

The criterion is about graded laws whose cubic relations are in normalized form.
\Cref{src:15.5} is about all structural laws of type $(1,e,D_e,g)$ with onto quadratic product.
Such a law may have top corrections, and its cubic map may have any rank.
The next proposition passes from the first class to the second.
The idea is that a structural law with onto quadratic product is determined, after a change of basis in the quadratic layer, by its cubic map alone, and that the laws whose cubic map is in general position are the graded laws of the criterion.
In the proof one inverts a determinant in the universal coefficients.
No coefficient of the given law is inverted.
This is why no condition on the rank of its cubic map is needed.

\begin{proposition}\label{app:PE1:corrections}
Let $e\ge1$ and $1\le g\le C_e$, and put $n=1+e+D_e+g$.
Consider structural laws of type $(1,e,D_e,g)$ with onto quadratic product, in the sense of \cref{src:15.1:def1}.
The top corrections of such a law are arbitrary, and no condition is put on its cubic map.
In particular the cubic map need not be onto.
The top layer may then contain any number of redundant directions, that is, directions outside the image of the cubic map, and the cubic map may be zero.
\begin{enumerate}[label=(\roman*)]
\item Suppose that the criterion holds for $(e,g)$ in characteristic zero and in every prime characteristic.
Then every such law, over every nonzero commutative ring $A$, has optimal multiplication rate: its rate is $n$.
\item Let $F_0$ be a prime field, that is, $\Q$ or $\F_p$, and suppose that the criterion holds for $(e,g)$ in the characteristic of $F_0$.
Then every such law over a nonzero commutative $F_0$-algebra $A$ has rate $n$.
\item Suppose that the criterion holds for $(e,g)$ over the algebraically closed field $K$.
Then every such law over $K$ is smoothable.
In particular every local algebra over $K$ whose radical Hilbert function is $(1,e,D_e,g)$ is smoothable.
\end{enumerate}
\end{proposition}

\begin{proof}
The lower bound $n$ for the rate is the unit flattening bound \eqref{eq:src:4.1}.
We prove the upper bound and the smoothability.
Fix a choice $\mathcal B_3$ of selected cubics, once and for all, the same in all characteristics.

Step 1 (the universal graded law).
Let $U$ be the polynomial ring over $\Z$ in variables $y_{kj}$, where $k$ runs over the selected cubics $m_k$ and $j$ over the omitted cubics $m_j$.
Let $G$ be the quotient of $U[x_1,\dots,x_e]$ by the ideal generated by the cubic forms
\[
f_j=m_j-\sum_ky_{kj}\,m_k
\]
and by all monomials of degree four.
This ideal is homogeneous.
It contains nothing of degree at most two, its part of degree three is spanned by the $f_j$, and it contains everything of degree at least four.
So $G$ is free over $U$ with the monomials of $\mathcal B$ as a basis.
It is a structural law of type $(1,e,D_e,g)$: the first layer is spanned by the variables, the quadratic layer by the quadratic monomials, and the top layer by the selected cubics.
Its quadratic product is the identity of $\Sym^2V$, and it has no top corrections.
We call $G$ the universal graded law.
A matrix $T\in A^{g\times l}$ over a ring $A$ defines a ring map $U\to A$, and we write $G_T$ for the law over $A$ obtained from $G$ by this base change.

We recall what \cref{loc:S08:upper} proves about $G$.
Let $P$ be the ring of polynomials over $\Z$ in the coordinates $x_{a,i}$ of $n$ points, localized at $\det E_{\mathcal B}$.
The coefficient ring map $U\to P$ sends $y_{kj}$ to the entry $T_{kj}$ of the bottom rows of $T=E^{-1}E_{\mathcal O}$.
Over $P[t]$ the evaluation algebra, with basis $t^{\deg m}v_m$ for $m\in\mathcal B$, is split after $t$ is inverted, and at $t=0$ it is the law $G_T$ over $P$ for this matrix $T$.
By the Laurent specialization lemma, \cref{src:14.9:lem1}, the base change of $G$ to $P$ has rate at most $n$.

Under the hypothesis of (i), \cref{app:PE1:lem2} shows that in every characteristic the criterion holds with respect to our fixed $\mathcal B_3$.
So the coefficient ring map is injective after tensoring with $\Q$ and with $\F_p$ for every prime $p$.
The rings $U$ and $P$ are torsionfree.
As in Step 3 of the proof of \cref{src:4.4}, it follows that $U\to P$ is injective and pure as a map of abelian groups.
By \cref{src:2.5} the law $G$ has rate at most $n$ over $U$.

Under the hypothesis of (ii), the coefficient ring map is injective after tensoring with an algebraic closure of $F_0$, hence after tensoring with $F_0$.
An injective linear map of vector spaces over $F_0$ has a linear retraction, so it is pure as a map of abelian groups.
By \cref{src:2.5} the law $G\otimes F_0$ has rate at most $n$ over $U\otimes F_0$.

Step 2 (a structural law with onto quadratic product is given by its cubic map).
Let $C=A1\oplus V\oplus W\oplus L$ be a structural law of type $(1,e,D_e,g)$ over a ring $A$, with onto quadratic product $\beta\colon\Sym^2V\to W$.
Both modules are free of rank $D_e$, so $\beta$ is an isomorphism, as noted after \cref{src:15.1:def2}.
Choose a basis $x_1,\dots,x_e$ of $V$ and a basis $\ell_1,\dots,\ell_g$ of $L$.
For a quadratic monomial $m=x_ix_j$ let $w_m\in C$ be the product of $x_i$ and $x_j$ in $C$.
Its component in $W$ is $\beta(m)$, and its component in $L$ is the top correction.
Since the elements $\beta(m)$ form a basis of $W$, the elements $w_m$ span a free submodule $W'$ with
\[
W'\oplus L=W\oplus L .
\]
The decomposition $C=A1\oplus V\oplus W'\oplus L$ is again structural.
Indeed $VV\subseteq W'$ by the definition of $W'$; next $VW'\subseteq V(W\oplus L)\subseteq L$; then $W'W'\subseteq(W\oplus L)^2=0$; and $L$ annihilates $V\oplus W'\oplus L$.
In the new decomposition the top corrections are zero.
The change from $W$ to $W'$ has absorbed them.

The products that remain are the products $x_i\,w_m$, which lie in $L$.
By associativity and commutativity, $x_i\,w_{x_jx_{j'}}$ is the product of $x_i$, $x_j$, $x_{j'}$ in $C$ and depends only on the cubic monomial $x_ix_jx_{j'}$.
So there is a linear map $\Phi\colon\Sym^3V\to L$, the cubic map, with $x_i\,w_m=\Phi(x_im)$ for every variable $x_i$ and every quadratic monomial $m$.
Write $\Phi(m)=\sum_r\phi_{r,m}\ell_r$ for a cubic monomial $m$.
In the basis formed by $1$, the $x_i$, the $w_m$ and the $\ell_r$, the law of $C$ is
\begin{equation}\label{eq:PE1:universal-law}
x_i\cdot x_j=w_{x_ix_j},\qquad x_i\cdot w_m=\sum_{r=1}^{g}\phi_{r,x_im}\,\ell_r,
\end{equation}
and all other products of two basis elements different from $1$ are zero.
Conversely, for an arbitrary matrix $(\phi_{r,m})$ with $g$ rows and $C_e$ columns these formulas define a commutative associative law.
The only products of three basis elements different from $1$ that are not zero, in either bracketing, are the products of three variables, and $(x_ix_j)x_{j'}=\sum_r\phi_{r,x_ix_jx_{j'}}\ell_r$ is symmetric in the three variables.

Let $U'$ be the polynomial ring over $\Z$ in $gC_e$ variables $\phi_{r,m}$, and let $C'$ be the law over $U'$ given by \eqref{eq:PE1:universal-law}.
We have shown that every structural law of type $(1,e,D_e,g)$ with onto quadratic product, over any ring $A$, is isomorphic to a base change of $C'$.
The multiplication tensors of isomorphic algebras differ by a change of basis and have the same asymptotic rank, and base change does not increase the asymptotic rank.
For (i) it therefore suffices to prove that $C'$ has rate at most $n$ over $U'$, and for (ii) that $C'\otimes F_0$ has rate at most $n$ over $U'\otimes F_0$.

Step 3 (the laws in general position are graded laws in normalized form).
Let $\Delta\in U'$ be the determinant of the square matrix $(\phi_{r,m})$ with $m$ running over the selected cubics.
Over the localization $U'[1/\Delta]$ the elements
\[
\ell'_m=\sum_r\phi_{r,m}\,\ell_r\qquad(m\in\mathcal B_3)
\]
form a basis of the top layer.
Let $T'$ be the matrix with entries in $U'[1/\Delta]$ that expresses the images of the omitted cubics in this basis,
\[
\sum_r\phi_{r,m_j}\,\ell_r=\sum_{k}T'_{kj}\,\ell'_{m_k}.
\]
In the basis $1$, $x_i$, $w_m$, $\ell'_m$ the law \eqref{eq:PE1:universal-law} reads as follows: $x_i\cdot w_m$ is $\ell'_{x_im}$ if the cubic $x_im$ is selected, and it is $\sum_kT'_{kj}\ell'_{m_k}$ if $x_im$ is the omitted cubic $m_j$.
These are the structure constants of the graded law $G_{T'}$ in its monomial basis.
So over $U'[1/\Delta]$ the law $C'$ is isomorphic to $G_{T'}$, a base change of the universal graded law.
By Step 1 it has rate at most $n$ over $U'[1/\Delta]$ in case (i), and over $U'[1/\Delta]\otimes F_0$ in case (ii).

Step 4 (purity of the localization).
The determinant $\Delta$ is a sum of $g!$ distinct monomials with coefficients $\pm1$.
So it is not zero modulo any prime $p$, and it is a nonzerodivisor in the domain $U'/pU'$.
If an element $f$ of $U'$ is divisible by $p$ in $U'[1/\Delta]$, then $\Delta^Nf\in pU'$ for some $N$, hence $f\in pU'$.
Both rings are torsionfree.
As in Step 3 of the proof of \cref{src:4.4}, one cancels $p$ and repeats the argument, and finds that $U'\to U'[1/\Delta]$ is pure as a map of abelian groups.
\Cref{src:2.5} and Step 3 give rate at most $n$ for $C'$ over $U'$.
This proves (i).
In case (ii) the map $U'\otimes F_0\to U'[1/\Delta]\otimes F_0$ is an injective linear map of vector spaces over $F_0$, hence pure as a map of abelian groups, and \cref{src:2.5} gives rate at most $n$ for $C'\otimes F_0$.
This proves (ii).

Step 5 (smoothability).
Assume that the criterion holds over $K$.
For $T\in K^{g\times l}$ the law $G_T$, written in the monomial basis $\mathcal B$ with the monomial $1$ first, is a law of rank $n$ over $K$ in the sense of \cref{sec:src:4.1}, and its structure constants are polynomials in $T$.
Let $X\in\mathcal C_{\mathcal B}$.
The structure constants of the evaluation algebra of $X$ in the basis $t^{\deg m}v_m$ are polynomials in $t$.
For a value $t_0\ne0$ of $t$ the vectors $t_0^{\deg m}v_m$ form a basis of $K^n$, and they are multiplied coordinatewise, so the law at $t_0$ is split.
At $t=0$ the law is $G_{\Theta(X)}$.
So the law, as a function of $t$, is a polynomial map from the affine line to the set of laws that sends every $t_0\ne0$ to a split law.
The inverse image of the closure of the split laws is closed and contains all $t_0\ne0$, hence it contains $0$.
Thus $G_{\Theta(X)}$ is smoothable in the sense of \cref{src:4.1:def1}.
The set of all $T$ for which $G_T$ is smoothable is closed in $K^{g\times l}$, since it is the inverse image of a closed set of laws under a polynomial map.
It contains $\Theta(\mathcal C_{\mathcal B})$, which is dense by \cref{app:PE1:lem3}.
Hence $G_T$ is smoothable for every $T$.

Now let $C_\Phi$ be the law \eqref{eq:PE1:universal-law} over $K$ for a matrix $\Phi=(\phi_{r,m})\in K^{g\times C_e}$.
If $\Delta(\Phi)\ne0$, then $C_\Phi$ is isomorphic to a law $G_T$ by Step 3, so it is smoothable.
The matrices $\Phi$ for which $C_\Phi$ is smoothable form a closed subset of the affine space $K^{g\times C_e}$ that contains the dense open set where $\Delta\ne0$.
So $C_\Phi$ is smoothable for every $\Phi$, and by Step 2 every structural law of type $(1,e,D_e,g)$ over $K$ with onto quadratic product is smoothable.

Lastly let $B$ be a local algebra over $K$ with maximal ideal $\mathfrak m$ and radical Hilbert function $(1,e,D_e,g)$.
Choose a complement $V$ of $\mathfrak m^2$ in $\mathfrak m$ and a complement $W$ of $\mathfrak m^3$ in $\mathfrak m^2$, and put $L=\mathfrak m^3$.
Then $VV\subseteq\mathfrak m^2=W\oplus L$, $VW\subseteq L$, $W^2\subseteq\mathfrak m^4=0$, and $L$ annihilates $\mathfrak m$.
So $B=K1\oplus V\oplus W\oplus L$ is a structural law of type $(1,e,D_e,g)$.
Its quadratic product is onto, because $\mathfrak m^2$ is spanned modulo $\mathfrak m^3$ by the products of two elements of $V$.
Hence $B$ is smoothable.
\end{proof}

\Cref{app:PE1:corrections} turns each statement about the criterion into the corresponding statements of \cref{src:15.5}.
If $\mathcal P_{e,k}$ holds in every characteristic, part (i) gives the result over an arbitrary base ring, as in part (v) of the theorem.
If $\mathcal P_{e,k}$ is known in one characteristic, part (ii) gives the result for algebras over the prime field, as in part (iv), and part (iii) gives the smoothability asserted in parts (i) and (ii) of the theorem.
The two cases differ only in Step 1, where purity over $\Z$ needs the criterion modulo every prime.
Since the cubic map is arbitrary, the laws whose top layer has redundant directions are included in all these statements, as asserted at the end of \cref{loc:S08:upper}.

\subsubsection{The induction step}\label{sec:app:PE1:step}

The construction of the step from $s$ to $s+1$ is given in \cref{loc:S08:upper}: a new coordinate $y$, the old points at $y=0$, new points in the two layers $y=1$ and $y=b$, the relations $Q_j$ and $Q_y$, and the new evaluation basis.
What remains is to show that the evaluation map of the new configuration is onto.
We reduce this to a statement about the new points alone.
The statement involves the two layers, the parameter $b$ and a tuple of cubic forms.
It does not involve the old configuration.
So it can be verified for explicit data, by a symbolic argument or by a computation, separately from the induction hypothesis.

In this subsection $s\ge1$ is the old embedding dimension and $k\ge1$ is the number of the extra cubic row.
We assume $g=C_s-s-k\ge1$ and put
\[
L=1+s+D_s,\qquad l=s+k,\qquad n=L+g .
\]
So $L$ is the number $L_0$ of lower monomials in $s$ variables, $l$ is the number of cubic relations, and $n$ is the length in dimension $s$.
The old variables are $x=(x_1,\dots,x_s)$, and $y$ is the new variable.
For a polynomial $f$ we write $[f]_d$ for its part of degree $d$ and $[f]_{\le2}$ for its part of degree at most two.

We recall the data of the step, in a slightly more general form.
Let $X_1\subset K^s$ be a set of $L$ points that is unisolvent for quadratics, let $X_b\subset K^s$ be a set of $s+1$ points that is unisolvent for affine functions, and let $b\in K$ be different from $0$ and $1$.
For a polynomial $f$ in $x$ of degree at most three put
\begin{equation}\label{eq:PE1:CBA}
C(f)=-I_{X_1,2}f,\qquad B(f)=-\frac{I_{X_b,1}\bigl(f+b\,C(f)\bigr)}{b(b-1)},\qquad A(f)=C(f)-B(f),
\end{equation}
and
\begin{equation}\label{eq:PE1:Q}
Q(f)=f+y\,C(f)+(y^2-y)\,B(f)=f+y\,A(f)+y^2B(f).
\end{equation}
The polynomial $C(f)$ has degree at most two, $B(f)$ has degree at most one, and all four expressions are linear in $f$.
For a cubic form $H_j$ these are the polynomials $C_j$, $B_j$, $A_j$, $Q_j$ of \cref{loc:S08:upper}.
We shall also apply the formulas to polynomials that are not homogeneous.
As in \cref{loc:S08:upper}, the polynomial $Q(f)$ vanishes at the points $(z,1)$ with $z\in X_1$ and at the points $(z,b)$ with $z\in X_b$, and $A(f)$ is the derivative of $Q(f)$ with respect to $y$ at $y=0$.
We write
\[
N=\{(z,1):z\in X_1\}\cup\{(z,b):z\in X_b\}
\]
for the set of new points, and $v=(z_v,y_v)$ for a new point.
There are $L+s+1=(s^2+5s+4)/2$ new points.
Let
\[
\Lambda=\spn\{y,\ yx_1,\ \dots,\ yx_s,\ y^2\}
\]
be the space spanned by the lower monomials in $(x,y)$ that are divisible by $y$.
It has dimension $s+2$, and the space of all polynomials of degree at most two in $(x,y)$ is $K[x]_{\le2}\oplus\Lambda$.
As before $Q_y=y(y-1)(y-b)$, with derivative $Q_y'$.

\begin{definition}\label{app:PE1:def3}
Let $X_1$, $X_b$, $b$ be as above, and let $H=(H_1,\dots,H_l)$ be a tuple of cubic forms in $x$.
Put $Q_j=Q(H_j)$ and $A_j=A(H_j)$.
The transported differential of these data is the linear map
\[
\tau=\tau(X_1,X_b,b,H)\colon\ (K^{s+1})^{N}\oplus\Lambda^{l+1}\oplus K[x]_{\le2}\longrightarrow(K^{N})^{l+1}
\]
defined as follows.
An element of the source is a triple $(\delta,r,q)$.
Here $\delta=(\delta_{v,1},\dots,\delta_{v,s},\delta_{v,y})_{v\in N}$ is a variation of the new points, $r=(r_1,\dots,r_l,r_y)$ is a tuple of elements of $\Lambda$, one for each of the equations $Q_1,\dots,Q_l,Q_y$, and $q$ is a polynomial of degree at most two in $x$.
The target has one component for each equation and each new point.
At the new point $v$, the component of $\tau(\delta,r,q)$ that belongs to $Q_j$ is
\begin{equation}\label{eq:PE1:tau-j}
\sum_{i=1}^{s}\partial_{x_i}Q_j(v)\,\delta_{v,i}+\partial_yQ_j(v)\,\delta_{v,y}+r_j(v)+\frac1b\,[A_j\,q]_{\le2}(z_v),
\end{equation}
and the component that belongs to $Q_y$ is
\begin{equation}\label{eq:PE1:tau-y}
Q_y'(y_v)\,\delta_{v,y}+r_y(v)+q(z_v).
\end{equation}
\end{definition}

As a matrix, $\tau$ has $(l+1)\abs{N}$ rows, one for each equation and each new point, and three kinds of columns.
\begin{enumerate}[label=(C\arabic*)]
\item The coordinates of the new points.
There are $(s+1)\abs N$ such columns, and the column of a coordinate of $v$ is zero outside the rows of $v$.
\item The lower variations $y$, $yx_1$, \dots, $yx_s$, $y^2$, taken independently in each of the $l+1$ equations.
There are $(l+1)(s+2)$ such columns.
The column of a monomial $\mu$ in the equation $Q$ has the entry $\mu(v)$ in the row of $Q$ at $v$, and it is zero in the rows of the other equations.
\item One column for each monomial $q$ of degree at most two in $x$.
There are $L$ such columns.
The column of $q$ has the entry $q(z_v)$ in the row of $Q_y$ at $v$ and the entry $[A_jq]_{\le2}(z_v)/b$ in the row of $Q_j$ at $v$.
\end{enumerate}
We call the columns (C3) transported.
A column of the first two kinds is the derivative of the equations at the new points with respect to one coordinate of a new point, or with respect to one coefficient of one equation.
A transported column varies $Q_y$ and at the same time all the $Q_j$.
The reason for this form will appear in the proof.
A variation of $Q_y$ by a polynomial in the old coordinates changes the values of $Q_y$ at the old points.
The change can be undone by moving the old points in the direction of $y$, and this in turn changes the values of the $Q_j$ at the old points.
The second entry of the transported column is what is left of the correction of that change.

\begin{theorem}\label{app:PE1:induction}
Let $K$ be an algebraically closed field, and let $s\ge1$ and $k\ge1$ be integers with $C_s-s-k\ge1$.
Suppose that $\mathcal P_{s,k}$ holds over $K$.
Suppose further that there are a set $X_1\subset K^s$ that is unisolvent for quadratics, a set $X_b\subset K^s$ that is unisolvent for affine functions, an element $b\ne0,1$ of $K$, and a tuple $H=(H_1,\dots,H_{s+k})$ of cubic forms in $s$ variables over $K$ such that the transported differential $\tau(X_1,X_b,b,H)$ is onto.
Then $\mathcal P_{s+1,k}$ holds over $K$.
\end{theorem}

The tuple $H$ in the second hypothesis is arbitrary.
It need not consist of the leading forms of the relations of a configuration in $K^s$, and the hypothesis has to be verified for one tuple only.

The proof combines three observations.
Firstly, the surjectivity of $\tau$ is an open condition on $H$, and by \cref{app:PE1:lem3} the old configuration can be chosen with leading forms in the open set.
Secondly, the relations $P_j$ of the old configuration have terms of degree less than three, which the forms $H_j$ do not have.
We make these terms small by placing the new points far away: the two layers are scaled by a factor $\rho$, and in the scaled coordinates $P_j$ becomes $H_j$ plus terms that carry positive powers of $\rho^{-1}$.
Thirdly, a variation of the new configuration helps to fill the new rows only if it leaves the old rows unchanged.
For the columns (C1) and (C2) this is automatic.
For a variation of $Q_y$ by a polynomial in the old coordinates one has to add corrections.
They are explicit up to a remainder that stays bounded as $\rho^{-1}$ tends to zero, and after the new rows are divided by $\rho^3$ they yield the transported column at $\rho^{-1}=0$.
All of this is algebra with polynomials in $\rho^{-1}$.
No limit in the analytic sense is taken, and no integer is inverted.

\begin{proof}
Step 1 (the hypothesis on $\tau$ is an open condition on $H$).
Fix $X_1$, $X_b$ and $b$ as in the hypothesis.
The maps $C$, $B$, $A$ of \eqref{eq:PE1:CBA} are linear.
So the entries of the matrix of $\tau(X_1,X_b,b,H)$ in \eqref{eq:PE1:tau-j} and \eqref{eq:PE1:tau-y} are polynomials of degree at most one in the coefficients of $H_1,\dots,H_l$.
The map $\tau$ is onto where one of the maximal minors of this matrix does not vanish.
Hence the set $\Omega$ of all tuples $H\in(K[x]_3)^l$ for which $\tau(X_1,X_b,b,H)$ is onto is Zariski open, and by hypothesis it is not empty.

Step 2 (the old configuration).
By \cref{app:PE1:lem3} there are a configuration $X=(x_1,\dots,x_n)$ in $K^s$ at which the criterion holds and a basis $P=(P_1,\dots,P_l)$ of $R(X)$ whose leading forms lie in $\Omega$.
From now on $H=(H_1,\dots,H_l)$ denotes this tuple of leading forms.
So $\tau(X_1,X_b,b,H)$ is onto, the points $x_a$ are distinct, $E_{\mathcal B}(X)$ is invertible for some evaluation basis $\mathcal B$, and the evaluation map $\varepsilon_{X,P}$ of \eqref{eq:PE1:eval} is onto.
We fix a linear map
\[
\eta\colon(K^n)^l\longrightarrow(K^s)^n\oplus\bigl(K[x]_{\le2}\bigr)^l\qquad\text{with}\qquad\varepsilon_{X,P}\circ\eta=\id .
\]

Step 3 (the new configuration).
Let $\rho$ be a nonzero element of $K$ and put $\sigma=\rho^{-1}$.
Define polynomials in a variable point $z=(z_1,\dots,z_s)$ by
\[
\widetilde P_j(z)=\rho^{-3}P_j(\rho z)=H_j(z)+\sigma\,[P_j]_2(z)+\sigma^2[P_j]_1(z)+\sigma^3[P_j]_0 .
\]
Apply \eqref{eq:PE1:CBA} and \eqref{eq:PE1:Q} to them, and write
\[
\widetilde C_j=C(\widetilde P_j),\qquad\widetilde B_j=B(\widetilde P_j),\qquad\widetilde A_j=A(\widetilde P_j),\qquad\widetilde Q_j=Q(\widetilde P_j).
\]
By linearity the coefficients of these polynomials are polynomials in $\sigma$, and at $\sigma=0$ they become $C_j$, $B_j$, $A_j$, $Q_j$, the polynomials attached to the form $H_j$.
Put
\begin{equation}\label{eq:PE1:Qrho}
Q^{\rho}_j(x,y)=\rho^{3}\,\widetilde Q_j(x/\rho,\,y)=P_j(x)+y\,\rho^3\widetilde C_j(x/\rho)+(y^2-y)\,\rho^3\widetilde B_j(x/\rho).
\end{equation}
Since $\widetilde C_j$ has degree at most two and $\widetilde B_j$ degree at most one, $Q^\rho_j$ is a polynomial of degree at most three in $(x,y)$.
We have
\begin{equation}\label{eq:PE1:Qrho-zero}
Q^\rho_j(x,0)=P_j(x),\qquad\partial_yQ^\rho_j(x,0)=\rho^3\widetilde A_j(x/\rho).
\end{equation}

The new configuration $X^+$ in $K^{s+1}$ consists of the old points $(x_a,0)$, $1\le a\le n$, and of the points
\[
v^\rho=(\rho z_v,\,y_v),\qquad v\in N,
\]
which we again call new points.
The old points are distinct and have $y=0$; the new points lie in the layers $y=1$ and $y=b$ and are distinct within each layer.
So $X^+$ has $n+L+s+1$ distinct points.
This is the length in dimension $s+1$ for the same $k$, as computed in \cref{loc:S08:upper}.
We check three facts.
\begin{enumerate}[label=(\alph*)]
\item The polynomials $Q^\rho_1,\dots,Q^\rho_l$ and $Q_y$ vanish on $X^+$.
For $Q_y$ this is clear.
By \eqref{eq:PE1:Qrho-zero}, $Q^\rho_j(x_a,0)=P_j(x_a)=0$.
At a new point, $Q^\rho_j(\rho z_v,y_v)=\rho^3\widetilde Q_j(z_v,y_v)=0$, because $\widetilde Q_j=Q(\widetilde P_j)$ vanishes on $N$.
\item Let $\mathcal B^+$ consist of $\mathcal B$, of the monomials $ym$ with $m$ of degree at most two in $x$, and of the monomials $y^2m$ with $m$ of degree at most one.
The matrix $E_{\mathcal B^+}(X^+)$ is invertible.
Indeed the monomials divisible by $y$ vanish at the old points, where the monomials of $\mathcal B$ have the invertible matrix $E_{\mathcal B}(X)$.
So it suffices that the monomials divisible by $y$ have an invertible matrix at the new points.
This is shown in \cref{loc:S08:upper} from the unisolvency of the two layers, and the scaled sets $\rho X_1$ and $\rho X_b$ are unisolvent like $X_1$ and $X_b$.
The set $\mathcal B^+$ contains all lower monomials in $s+1$ variables, and the cubic monomials outside $\mathcal B^+$ are the old omitted cubics and $y^3$.
\item The polynomials $Q^\rho_1,\dots,Q^\rho_l,Q_y$ form a basis of $R(X^+)$.
By (b) and \cref{app:PE1:lem1}, applied in dimension $s+1$, the space $R(X^+)$ has dimension $l+1$, and by (a) it contains these $l+1$ polynomials.
They are linearly independent: the leading form of $Q_y$ is $y^3$, and by \eqref{eq:PE1:Qrho-zero} the leading form of $Q^\rho_j$ becomes $H_j$ when $y$ is set to zero.
If $\sum_jc_jQ^\rho_j+cQ_y=0$, then setting $y=0$ in the leading forms gives $\sum_jc_jH_j=0$, so all $c_j$ vanish by \cref{app:PE1:lem1}, and then $c=0$.
\end{enumerate}
We write $\mathcal Q$ for the basis in (c).
By (b), (c) and \cref{app:PE1:def2} it suffices to find a value of $\rho$ for which the evaluation map $\varepsilon^+=\varepsilon_{X^+,\mathcal Q}$ is onto.

Step 4 (the evaluation map of the new configuration).
An element of the source of $\varepsilon^+$ consists of the following data: for each old point a variation $(\delta x_a,\delta y_a)\in K^s\times K$; for each new point a variation $\delta_v=(\delta_{v,1},\dots,\delta_{v,s},\delta_{v,y})$; for each $j\le l$ a variation $p_j+r_j$ of the lower terms of $Q^\rho_j$, with $p_j\in K[x]_{\le2}$ and $r_j\in\Lambda$; and a variation $q_y+r_y$ of the lower terms of $Q_y$, with $q_y\in K[x]_{\le2}$ and $r_y\in\Lambda$.
The target has one component for each of the $l+1$ equations and each point of $X^+$.
We speak of old rows and new rows, according to the point.
By \eqref{eq:PE1:eval} and \eqref{eq:PE1:Qrho-zero} the components are as follows.
At the old point $(x_a,0)$:
\begin{align}
\text{for }Q_y:&\qquad b\,\delta y_a+q_y(x_a),\label{eq:PE1:old-y}\\
\text{for }Q^\rho_j:&\qquad\sum_{i=1}^{s}\partial_iP_j(x_a)\,\delta x_{a,i}+\rho^3\widetilde A_j(x_a/\rho)\,\delta y_a+p_j(x_a).\label{eq:PE1:old-j}
\end{align}
Here we used that $Q_y$ does not depend on $x$, that $Q_y'(0)=b$, and that the elements of $\Lambda$ vanish at $y=0$.
At the new point $v^\rho$:
\begin{align}
\text{for }Q_y:&\qquad Q_y'(y_v)\,\delta_{v,y}+r_y(v^\rho)+q_y(\rho z_v),\label{eq:PE1:new-y}\\
\text{for }Q^\rho_j:&\qquad\sum_{i=1}^{s}\partial_{x_i}Q^\rho_j(v^\rho)\,\delta_{v,i}+\partial_yQ^\rho_j(v^\rho)\,\delta_{v,y}+r_j(v^\rho)+p_j(\rho z_v).\label{eq:PE1:new-j}
\end{align}

Step 5 (the old rows can be prescribed).
Let arbitrary values be given for the old rows.
By \eqref{eq:PE1:old-y} the old rows of $Q_y$ take the given values if we set $\delta y_a$ equal to the given value divided by $b$, with $q_y=0$.
With these $\delta y_a$, the old rows of the $Q^\rho_j$ in \eqref{eq:PE1:old-j} take the given values for a suitable choice of the $\delta x_a$ and the $p_j$, because $\varepsilon_{X,P}$ is onto.
So the old rows of $\varepsilon^+$ are onto.
It follows that $\varepsilon^+$ is onto as soon as the following holds:
\begin{equation}\label{eq:PE1:star}
\begin{minipage}{0.86\textwidth}
the elements of the source whose old rows are all zero have new rows that fill the entire space $(K^N)^{l+1}$ of new rows.
\end{minipage}
\end{equation}
Indeed, given a target vector, one first takes an element with the required old rows, and then adds an element with zero old rows that corrects the new rows.

Step 6 (elements with zero old rows).
There are two families of such elements.

The first family consists of the elements for which only the variations $\delta_v$ of the new points and the variations $r_1,\dots,r_l,r_y\in\Lambda$ are different from zero.
Their old rows vanish by \eqref{eq:PE1:old-y} and \eqref{eq:PE1:old-j}.

The second family has one element $\mathfrak t_q$ for each polynomial $q\in K[x]_{\le2}$.
We define $\mathfrak t_q$ in three parts.
\begin{enumerate}[label=(\roman*)]
\item The lower terms of $Q_y$ are varied by the polynomial $q_y(x)=q(x/\rho)$.
\item Each old point is moved in the direction of $y$ by $\delta y_a=-q(x_a/\rho)/b$.
By \eqref{eq:PE1:old-y} the old rows of $Q_y$ are then zero.
\item By \eqref{eq:PE1:old-j} the motion (ii) contributes $-\rho^3\,\widetilde A_j(x_a/\rho)\,q(x_a/\rho)/b$ to the old row of $Q^\rho_j$ at $x_a$.
We cancel the part of degree at most two of the product $\widetilde A_jq$ by a variation of the lower terms of $Q^\rho_j$, namely by the polynomial
\begin{equation}\label{eq:PE1:Lj}
L_j(x)=\frac{\rho^3}{b}\,\bigl[\widetilde A_j\,q\bigr]_{\le2}(x/\rho).
\end{equation}
The product $\widetilde A_jq$ has degree at most four.
What remains in the old row of $Q^\rho_j$ at $x_a$ after (ii) and \eqref{eq:PE1:Lj} is
\begin{equation}\label{eq:PE1:remainder}
r_{q}(j,a)=-\frac{\rho^3}{b}\Bigl(\bigl[\widetilde A_jq\bigr]_3(x_a/\rho)+\bigl[\widetilde A_jq\bigr]_4(x_a/\rho)\Bigr)
=-\frac1b\Bigl(\bigl[\widetilde A_jq\bigr]_3(x_a)+\sigma\,\bigl[\widetilde A_jq\bigr]_4(x_a)\Bigr).
\end{equation}
We cancel this remainder with the old configuration: let $(\delta x,p')=-\eta(r_q)$, move the old points by $\delta x$ in the old coordinates, and vary the lower terms of $Q^\rho_j$ by $p'_j$ in addition.
\end{enumerate}
So in $\mathfrak t_q$ the lower terms of $Q^\rho_j$ are varied by $p_j=L_j+p'_j$, the old points are varied by $(\delta x_a,\delta y_a)$, the lower terms of $Q_y$ by $q_y$, and all other components are zero.
By construction the old rows of $\mathfrak t_q$ vanish: those of $Q_y$ by (ii), and those of $Q^\rho_j$ because $\varepsilon_{X,P}(\delta x,p')=-r_q$.

The right side of \eqref{eq:PE1:remainder} is a polynomial in $\sigma$, since the coefficients of $\widetilde A_j$ are.
The map $\eta$ does not depend on $\rho$.
Hence the coordinates of $\delta x$ and the coefficients of the polynomials $p'_j$ are polynomials in $\sigma$.

The new rows of $\mathfrak t_q$ are read off from \eqref{eq:PE1:new-y} and \eqref{eq:PE1:new-j}.
The new points are not moved, so at $v^\rho$ the row of $Q_y$ is $q_y(\rho z_v)=q(z_v)$, and the row of $Q^\rho_j$ is
\begin{equation}\label{eq:PE1:tq-new}
p_j(\rho z_v)=\frac{\rho^3}{b}\,\bigl[\widetilde A_j\,q\bigr]_{\le2}(z_v)+p'_j(\rho z_v).
\end{equation}

Step 7 (normalization).
We divide the new rows of the equations $Q^\rho_1,\dots,Q^\rho_l$ by $\rho^3$ and leave the new rows of $Q_y$ unchanged.
We use the following elements with zero old rows.
\begin{enumerate}[label=(\arabic*)]
\item For each new point $v$ and each $i\le s$, the variation of $v^\rho$ by $\rho$ in the coordinate $x_i$; and the variation of $v^\rho$ by $1$ in the coordinate $y$.
\item For each $j\le l$, the variations of the lower terms of $Q^\rho_j$ by $\rho^3y$, by $\rho^2yx_i$ for $i\le s$, and by $\rho^3y^2$; and the variations of the lower terms of $Q_y$ by $y$, by $\rho^{-1}yx_i$, and by $y^2$.
\item For each monomial $q$ of degree at most two in $x$, the element $\mathfrak t_q$.
\end{enumerate}
Let $M(\sigma)$ be the matrix whose columns are the normalized new rows of these elements.
Its rows are indexed, like those of $\tau$, by the equations and the new points, and its columns correspond to the columns (C1), (C2), (C3) of $\tau$.
We compute its entries.

Columns (1).
From \eqref{eq:PE1:Qrho} we get $\partial_{x_i}Q^\rho_j(x,y)=\rho^2\,\partial_{z_i}\widetilde Q_j(x/\rho,y)$ and $\partial_yQ^\rho_j(x,y)=\rho^3\,\partial_y\widetilde Q_j(x/\rho,y)$.
By \eqref{eq:PE1:new-j}, after the division by $\rho^3$, the variation by $\rho$ in $x_i$ has the entry $\partial_{z_i}\widetilde Q_j(z_v,y_v)$ in the row of $Q^\rho_j$ at $v$, and the variation in $y$ has the entry $\partial_y\widetilde Q_j(z_v,y_v)$.
By \eqref{eq:PE1:new-y} the rows of $Q_y$ at $v$ have the entries $0$ and $Q_y'(y_v)$.

Columns (2).
At $v^\rho=(\rho z_v,y_v)$ the monomials $\rho^3y$, $\rho^2yx_i$, $\rho^3y^2$ take the values $\rho^3y_v$, $\rho^3y_vz_{v,i}$, $\rho^3y_v^2$.
After the division by $\rho^3$ these are the values at $v$ of $y$, $yx_i$, $y^2$.
For $Q_y$ the monomials $y$, $\rho^{-1}yx_i$, $y^2$ take the values $y_v$, $y_vz_{v,i}$, $y_v^2$ at $v^\rho$.

Columns (3).
The row of $Q_y$ at $v$ has the entry $q(z_v)$.
By \eqref{eq:PE1:tq-new} the row of $Q^\rho_j$ at $v$, divided by $\rho^3$, has the entry
\[
\frac1b\,\bigl[\widetilde A_j\,q\bigr]_{\le2}(z_v)+\rho^{-3}p'_j(\rho z_v)
=\frac1b\,\bigl[\widetilde A_j\,q\bigr]_{\le2}(z_v)+\sum_{d=0}^{2}\sigma^{3-d}\,[p'_j]_d(z_v).
\]
The last sum is a polynomial in $\sigma$ that is divisible by $\sigma$, because the coefficients of $p'_j$ are polynomials in $\sigma$.

Thus all entries of $M(\sigma)$ are polynomials in $\sigma$.
At $\sigma=0$ the polynomials $\widetilde Q_j$ and $\widetilde A_j$ become $Q_j=Q(H_j)$ and $A_j=A(H_j)$, and the last sum vanishes.
Comparing with \eqref{eq:PE1:tau-j} and \eqref{eq:PE1:tau-y} we find that
\[
M(0)\ \text{is the matrix of}\ \tau(X_1,X_b,b,H).
\]

Step 8 (the choice of $\rho$).
By Step 2 the map $\tau(X_1,X_b,b,H)$ is onto, so some maximal minor of $M(0)$ is not zero.
The same minor of $M(\sigma)$ is a polynomial in $\sigma$ with nonzero constant term.
Since $K$ is infinite, there is a nonzero $\sigma_0\in K$ at which it does not vanish.
Put $\rho=\sigma_0^{-1}$.
For this $\rho$ the columns of $M(\sigma_0)$ span the space of new rows.
The division of some rows by $\rho^3$ is an automorphism of this space, so \eqref{eq:PE1:star} holds, and by Step 5 the map $\varepsilon^+$ is onto.
By Step 3 the criterion holds at $X^+$, which is a configuration in $K^{s+1}$ for $g=C_{s+1}-(s+1)-k$.
This is $\mathcal P_{s+1,k}$.
\end{proof}

The proof shows a little more than the statement.
The configuration in dimension $s+1$ consists of a configuration in dimension $s$, placed in the hyperplane $y=0$, and of the two layers $\rho X_1$ and $\rho X_b$ at $y=1$ and $y=b$, for all but finitely many values of $\rho$.
Its evaluation basis is the old one together with the monomials of degree at most three that are divisible by $y$, except $y^3$.

If the columns (C1) and (C2) alone span the target of $\tau$, the transported columns are not needed.
We state this case separately, since it is the form in which the step is used on the second extra cubic row.

\begin{corollary}\label{app:PE1:cor1}
In the situation of \cref{app:PE1:induction}, suppose that the evaluation differential of the equations $Q_1,\dots,Q_{s+k},Q_y$ at the new points is onto when only the coordinates of the new points and the lower variations $y$, $yx_1$, \dots, $yx_s$, $y^2$ in each of the $s+k+1$ equations are varied.
This says that the restriction of $\tau(X_1,X_b,b,H)$ to the columns (C1) and (C2) is onto.
If $\mathcal P_{s,k}$ holds over $K$, then $\mathcal P_{s+1,k}$ holds over $K$.
\end{corollary}

\begin{proof}
If the restriction of $\tau$ to a part of its source is onto, then $\tau$ is onto, and \cref{app:PE1:induction} applies.
\end{proof}

The matrix of $\tau$ is sparse in its first columns: the coordinates of a new point enter only the rows of that point.
One removes these columns by an elimination at each point.
What is left is the matrix that the certificates of \cref{sec:app:PE1:certificates} and the later parts of this appendix deal with.

\begin{lemma}\label{app:PE1:lem4}
Let $\tau=\tau(X_1,X_b,b,H)$ be as in \cref{app:PE1:def3}.
For an equation $Q$ among $Q_1,\dots,Q_l,Q_y$ and a new point $v$, let $\nabla Q(v)\in K^{s+1}$ be the vector of the derivatives of $Q$ at $v$ with respect to $x_1,\dots,x_s,y$.
Suppose that for every new point $v$ a set $I_v$ of $s+1$ of the equations is given whose gradients $\nabla Q'(v)$, $Q'\in I_v$, are linearly independent.
For each of the $k$ equations $Q\notin I_v$ write
\[
\nabla Q(v)=\sum_{Q'\in I_v}\lambda_{v,Q,Q'}\,\nabla Q'(v).
\]
The residual matrix has one row for each new point $v$ and each equation $Q\notin I_v$, and one column for each column of $\tau$ of the kinds (C2) and (C3).
Its row $(v,Q)$ is the row of $Q$ at $v$ in the matrix of $\tau$, minus the sum over $Q'\in I_v$ of $\lambda_{v,Q,Q'}$ times the row of $Q'$ at $v$, restricted to these columns.
\begin{enumerate}[label=(\roman*)]
\item The rank of $\tau$ is $(s+1)\abs N$ plus the rank of the residual matrix.
In particular $\tau$ is onto if and only if the residual matrix has full row rank.
\item The residual matrix has
\[
k\,\abs N=\frac{k\,(s^2+5s+4)}{2}\ \text{rows}\qquad\text{and}\qquad(s+k+1)(s+2)+L\ \text{columns}.
\]
For $k=3$ it has $3(s^2+5s+4)/2$ rows and three more columns than rows.
\item The same holds for the restriction of $\tau$ to the columns (C1) and (C2), with a residual matrix that has the same rows and only the $(s+k+1)(s+2)$ columns of kind (C2).
For $k=2$ this matrix has $s^2+5s+4$ rows and $s^2+5s+6$ columns.
\end{enumerate}
\end{lemma}

\begin{proof}
The row operations in the definition of the residual matrix are invertible.
After they are carried out, the rows $(v,Q)$ with $Q\notin I_v$ vanish in all columns (C1): in the columns of $v$ by the choice of the $\lambda$, and in the columns of the other points because all rows of $v$ vanish there.
In the columns (C1) of the point $v$, the remaining rows of $v$, those of the equations in $I_v$, form the invertible matrix of the gradients.
These blocks belong to disjoint sets of rows and columns for different $v$.
So the rank of $\tau$ is the sum of the ranks of the blocks, which is $(s+1)\abs N$, and of the rank of the rows $(v,Q)$, $Q\notin I_v$, in the other columns.
This is (i).
The map $\tau$ has $(l+1)\abs N$ rows, and $(l+1)-(s+1)=k$, so $\tau$ is onto if and only if the residual matrix has rank $k\abs N$.
The number of the columns (C2) is $(l+1)(s+2)=(s+k+1)(s+2)$, and there are $L$ columns (C3).
For $k=3$,
\[
(s+4)(s+2)+1+s+\frac{s(s+1)}2=\frac{3s^2+15s+18}{2}=\frac{3(s^2+5s+4)}2+3 .
\]
The same argument applies when the columns (C3) are left out, and $(s+3)(s+2)=s^2+5s+6$.
\end{proof}

\begin{remark}\label{app:PE1:rem1}
The count in \cref{app:PE1:lem4} shows how far the method can reach.
The number of columns of the residual matrix minus the number of its rows is
\[
(s+k+1)(s+2)+L-k\,\frac{(s+1)(s+4)}2 .
\]
For $k=3$ this is $3$, and for $k=4$ it is $-(s^2+3s-6)/2$, which is negative for $s\ge2$.
So for $k\ge4$ and $s\ge2$ the transported differential is never onto, and \cref{app:PE1:induction} gives nothing beyond the third extra cubic row.
Without the transported columns the difference is $2$ for $k=2$, and for $k=3$ it is $-(s+4)(s-1)/2$.
So on the third row the columns (C1) and (C2) do not suffice when $s\ge2$, and the transported columns are needed there.
\end{remark}

Repeated application of the theorem gives the form in which it is used.

\begin{corollary}\label{app:PE1:cor2}
Let $K$ be an algebraically closed field, let $k\ge1$, and let $s_0\le s_1$ be integers with $C_{s_0}-s_0-k\ge1$.
Suppose that $\mathcal P_{s_0,k}$ holds over $K$, and that for every $s$ with $s_0\le s<s_1$ there are data $X_1$, $X_b$, $b$, $H$ over $K$ in dimension $s$ for which the transported differential is onto.
Then $\mathcal P_{e,k}$ holds over $K$ for every $e$ with $s_0\le e\le s_1$.
\end{corollary}

\begin{proof}
This is \cref{app:PE1:induction}, applied for $s=s_0,\dots,s_1-1$.
The condition $C_s-s-k\ge1$ holds for all these $s$, because $C_s-s$ increases with $s$.
\end{proof}

\Cref{app:PE1:induction,app:PE1:cor2} reduce the proof of $\mathcal P_{e,k}$ over a field $K$, for all $e$ from some $s_0$ on, to two things.
One is a starting case $\mathcal P_{s_0,k}$ over $K$.
The other is, for every $s\ge s_0$, a single choice of $X_1$, $X_b$, $b$ and $H$ over $K$ for which the transported differential is onto.
By \cref{app:PE1:lem4} this second statement says that a matrix with $k(s^2+5s+4)/2$ rows has full row rank, when the gradients at the new points are independent.
Nothing else has to be shown.
In particular no property of the old configuration enters, apart from the induction hypothesis.

The starting cases, and the step for finitely many values of $s$ in every characteristic, are established in \cref{sec:app:PE1:certificates} by exact computation.
By \cref{app:PE1:start} below, $\mathcal P_{e,2}$ holds in every characteristic for $3\le e\le60$, and $\mathcal P_{e,3}$ for $3\le e\le36$.
So, after this reduction, the positive statements of \cref{src:15.5} on the two rows follow from the following statement $(\mathrm S_k)$, for $k=2$ and $k=3$:
\begin{equation}\label{eq:PE1:Sk}
\begin{minipage}{0.86\textwidth}
for every $s\ge s_k$, where $s_2=60$ and $s_3=36$, there are a set $X_1\subset K^s$ unisolvent for quadratics, a set $X_b\subset K^s$ unisolvent for affine functions, an element $b\ne0,1$ of $K$ and a tuple $H$ of $s+k$ cubic forms over $K$ for which the transported differential $\tau(X_1,X_b,b,H)$ is onto.
\end{minipage}
\end{equation}
For a result over an arbitrary base ring, $(\mathrm S_k)$ is needed over every algebraically closed field.
For a result over a single prime field, it is needed over an algebraic closure of that field.
By \cref{app:PE1:lem4} the statement $(\mathrm S_k)$ says that a matrix with $k(s^2+5s+4)/2$ rows has full row rank, once the gradients of $s+1$ of the equations are independent at every new point.
That such matrices have full row rank for all large $s$ is what the other parts of this appendix prove.
\Cref{sec:app:PE2} proves it for $k=2$ over every algebraically closed field.
\Cref{sec:app:PE3} proves it for $k=3$ in characteristic zero, and in positive characteristic for the cyclic constructions whose cycle has a length prime to the characteristic.
\Cref{sec:app:PE4} treats $k=3$ and the old embedding dimensions that are divisible by the characteristic.
In positive characteristic these proofs rest on the fact that certain determinants, one for each mode, have no common root.
This fact is established in \cref{sec:app:PE5} for all primes outside a finite set, and for the primes through $89$.

\subsubsection{Three explicit choices of the two layers}\label{sec:app:PE1:families}

\Cref{app:PE1:induction} asks for one choice of the two layers and of the cubic forms.
In this subsection we write out three choices.
They have the same first layer, and they differ in one point of the second layer and in the extra cubics.
They are the choices used by the certificates of \cref{sec:app:PE1:certificates}: the first on the second extra cubic row, the other two on the third.
For each of them, the gradients of $s+1$ of the equations are independent at every new point by inspection, so that \cref{app:PE1:lem4} applies, and the residual matrix is given by explicit formulas.
A second elimination, at the points of the first layer that have two nonzero coordinates, brings the number of rows down from a quadratic to a linear function of $s$.

Throughout this subsection $s\ge3$, the indices of the coordinates are read modulo $s$, and $e_1,\dots,e_s$ are the standard basis vectors of $K^s$.
We write $\mathbf 1=e_1+\dots+e_s$ and $\sigma_i=\sum_{j\ne i}x_j$.
The parameters are two elements $a,b$ of $K$.
Put $t=b(1+a)-1$ and assume that
\begin{equation}\label{eq:PE1:nonzero}
a,\quad a-1,\quad b,\quad b-1,\quad t,\quad t-1,\quad 1-(-t)^s\qquad\text{are not zero.}
\end{equation}
The first layer is
\[
X_1=\{0\}\cup\{e_i,\ a\,e_i:1\le i\le s\}\cup\{e_i+e_j:1\le i<j\le s\}.
\]
We call the points $e_i+e_j$ the pair points.
The second layer contains the cycle
\[
\mathcal Z=\{e_i+t\,e_{i+1}:1\le i\le s\}
\]
and one more point.
The three choices are as follows.
\begin{enumerate}[label=(\Alph*)]
\item Here $k=2$.
The second layer is $X_b=\{0\}\cup\mathcal Z$.
The cubic forms are $x_1^3,\dots,x_s^3$ and the two components of
\begin{equation}\label{eq:PE1:Hx}
H^\times=\sum_{i=1}^{s}u_i\,x_i^2\,\sigma_i,\qquad u_i\in K^k .
\end{equation}
\item Here $k=3$.
The second layer is $X_b=\{e_1\}\cup\mathcal Z$.
The cubic forms are $x_1^3,\dots,x_s^3$ and the three components of \eqref{eq:PE1:Hx}, with $u_i\in K^3$.
\item Here $k=3$, and we assume in addition that $1+t-s\ne0$ in $K$.
The second layer is $X_b=\{\mathbf 1\}\cup\mathcal Z$.
The cubic forms are $x_1^3,\dots,x_s^3$ and the three components of
\[
H^\times=\Bigl(\ \sum_ix_i^2\sigma_i,\quad\sum_iw_i\,x_i^2\sigma_i,\quad e_3(x)\Bigr),\qquad w_i\in K,
\]
where $e_3(x)=\sum_{i<j<m}x_ix_jx_m$ is the third elementary symmetric polynomial.
For the first two components we put $u_i=(1,w_i)\in K^2$.
\end{enumerate}
In all three cases we write $Q_i=Q(x_i^3)$ for the equations of the coordinate cubics and $Q^\times=Q(H^\times)$ for the vector of the $k$ extra equations, with the notation \eqref{eq:PE1:Q}.
We call $x_1^3,\dots,x_s^3$ the coordinate cubics and the components of $H^\times$ the extra cubics.

The parameter $t$ is chosen so that the coordinate cubics behave in the same way on both layers.
Every coordinate of a point of the first layer is $0$, $1$ or $a$, and every coordinate of a point of the second layer is $0$, $1$ or $t$.
The next lemma shows that $Q_i$ restricts to $x_i(x_i-1)(x_i-a)$ on the layer $y=1$ and to $x_i(x_i-1)(x_i-t)$ on the layer $y=b$.

\begin{lemma}\label{app:PE1:lem5}
Assume \eqref{eq:PE1:nonzero}.
\begin{enumerate}[label=(\roman*)]
\item The set $X_1$ has $L=1+s+D_s$ points and is unisolvent for quadratics.
\item The linear map $\alpha\mapsto(\alpha_i+t\,\alpha_{i+1})_i$ of $K^s$ is invertible, and its inverse sends $Y=(Y_i)$ to
\begin{equation}\label{eq:PE1:cyclic-inverse}
\zeta_i=\frac{1}{1-(-t)^s}\sum_{m=0}^{s-1}(-t)^m\,Y_{i+m}.
\end{equation}
Moreover $1+t\ne0$.
Each of the sets $\{0\}\cup\mathcal Z$ and $\{e_1\}\cup\mathcal Z$ has $s+1$ points and is unisolvent for affine functions, and the same holds for $\{\mathbf 1\}\cup\mathcal Z$ if $1+t-s\ne0$.
\item For each of the three second layers,
\[
C(x_i^3)=-(1+a)\,x_i^2+a\,x_i,\qquad B(x_i^3)=\frac{x_i}{b},
\]
so that
\begin{gather*}
Q_i=x_i^3-y\bigl((1+a)x_i^2-a\,x_i\bigr)+(y^2-y)\,\frac{x_i}{b},\\
Q_i(x,1)=x_i(x_i-1)(x_i-a),\qquad Q_i(x,b)=x_i(x_i-1)(x_i-t).
\end{gather*}
\item We have $\partial_{x_j}Q_i=0$ for $j\ne i$.
At a new point $v$ the derivative $\partial_{x_i}Q_i(v)$ equals $a$, $1-a$, $a(a-1)$ if $y_v=1$ and the $i$th coordinate of $z_v$ is $0$, $1$, $a$, and it equals $t$, $1-t$, $t(t-1)$ if $y_v=b$ and that coordinate is $0$, $1$, $t$.
Further $Q_y'(1)=1-b$ and $Q_y'(b)=b(b-1)$.
All these values are different from zero.
Hence the gradients of $Q_1,\dots,Q_s,Q_y$ are linearly independent at every new point.
\end{enumerate}
\end{lemma}

\begin{proof}
(i) The number of points is $1+2s+\binom s2=1+s+D_s$.
Let $f$ be a polynomial of degree at most two that vanishes on $X_1$.
Its constant term is $f(0)=0$.
On the $i$th coordinate axis $f$ is $\alpha\,x_i+\gamma\,x_i^2$, and it vanishes at $x_i=1$ and at $x_i=a$.
So $\alpha+\gamma=0$ and $\alpha+a\gamma=0$, and since $a\ne1$ both coefficients are zero.
Then $f(e_i+e_j)$ is the coefficient of $x_ix_j$ in $f$, which is zero as well.
So $f=0$, and a set of $L$ points on which no nonzero quadratic polynomial vanishes is unisolvent for quadratics.

(ii) Let $S$ be the cyclic shift $(S\alpha)_i=\alpha_{i+1}$.
The map in question is $I+tS$, and since $S^s=I$ we have
\[
(I+tS)\sum_{m=0}^{s-1}(-t)^mS^m=\bigl(1-(-t)^s\bigr)I .
\]
This gives the inverse.
The constant vector is multiplied by $1+t$ under $I+tS$, so $1+t\ne0$.
For $s\ge3$ the points of $\mathcal Z$ are distinct, and each has two nonzero coordinates, whereas $0$, $e_1$, $\mathbf 1$ have none, one and $s$.
Let $\alpha_0+\sum_i\alpha_ix_i$ be an affine function that vanishes on $\mathcal Z$.
Then $\alpha_i+t\alpha_{i+1}=-\alpha_0$ for all $i$, and by the invertibility just proved $\alpha_i=-\alpha_0/(1+t)$ for all $i$.
The value of the function at $0$ is $\alpha_0$, its value at $e_1$ is $\alpha_0\,t/(1+t)$, and its value at $\mathbf 1$ is $\alpha_0\,(1+t-s)/(1+t)$.
In each of the three cases the vanishing of this value forces $\alpha_0=0$, and then the function is zero.

(iii) On $X_1$ the coordinate $x_i$ takes only the values $0$, $1$, $a$.
The polynomial $x_i^3-x_i(x_i-1)(x_i-a)=(1+a)x_i^2-a\,x_i$ has degree two and agrees with $x_i^3$ on $X_1$.
By (i) it is $I_{X_1,2}(x_i^3)$, which gives $C(x_i^3)$.
On the second layer $x_i$ takes only the values $0$, $1$, $t$.
Since $b(1+a)=1+t$ and $ab=t+1-b$,
\[
x_i^3+b\,C(x_i^3)=x_i^3-(1+t)\,x_i^2+(t+1-b)\,x_i=x_i(x_i-1)(x_i-t)+(1-b)\,x_i .
\]
So $x_i^3+b\,C(x_i^3)$ agrees with the affine function $(1-b)x_i$ on the second layer, and $B(x_i^3)=-(1-b)x_i/(b(b-1))=x_i/b$.
The formulas for $Q_i$ at $y=1$ and at $y=b$ follow by substitution.

(iv) The polynomial $Q_i$ involves only $x_i$ and $y$.
The derivative of $x(x-1)(x-c)$ is $c$ at $x=0$, it is $1-c$ at $x=1$, and it is $c(c-1)$ at $x=c$.
With $c=a$ and $c=t$ this gives the values of $\partial_{x_i}Q_i$, by (iii).
The derivative of $y(y-1)(y-b)$ at $y=1$ is $1-b$, and at $y=b$ it is $b(b-1)$.
These values are not zero by \eqref{eq:PE1:nonzero}.
The matrix of the derivatives of $Q_1,\dots,Q_s,Q_y$ with respect to $x_1,\dots,x_s,y$ is triangular, with these values on the diagonal.
\end{proof}

Next we compute the polynomials $C$ and $B$ of the extra cubics.

\begin{lemma}\label{app:PE1:lem6}
Assume \eqref{eq:PE1:nonzero}.
For vectors $u_i$ as in the choices (A), (B), (C) put
\[
Y_i=-\frac{t\,\bigl((1-b)\,u_i+(t-b)\,u_{i+1}\bigr)}{b(b-1)},
\]
and let $\zeta_i$ be given by \eqref{eq:PE1:cyclic-inverse}, componentwise, so that $\zeta_i+t\,\zeta_{i+1}=Y_i$.
\begin{enumerate}[label=(\roman*)]
\item In the cases (A) and (B), and for the first two components in the case (C),
\[
C(H^\times)=-\sum_iu_i\,x_i\,\sigma_i,\qquad B(H^\times)=\beta_0+\sum_i\beta_i\,x_i,
\]
where
\begin{align*}
\text{in case (A):}&\qquad\beta_0=0,&&\beta_i=\zeta_i;\\
\text{in case (B):}&\qquad\beta_0=-\frac{(1+t)\,\zeta_1}{t},&&\beta_i=\zeta_i+\frac{\zeta_1}{t};\\
\text{in case (C):}&\qquad\beta_0=\frac{1+t}{1+t-s}\Bigl(\frac{s-1}{b}\sum_iu_i-\sum_i\zeta_i\Bigr),&&\beta_i=\zeta_i-\frac{\beta_0}{1+t}.
\end{align*}
\item In the case (C), for the third component,
\[
C(e_3)=0,\qquad B(e_3)=c_3\Bigl(1-\frac{x_1+\dots+x_s}{1+t}\Bigr),\qquad c_3=-\frac{\binom s3\,(1+t)}{b(b-1)(1+t-s)} .
\]
Here the binomial coefficient is an integer, read in $K$.
\end{enumerate}
\end{lemma}

\begin{proof}
The form $\sum_iu_ix_i^2\sigma_i$ vanishes at the points with at most one nonzero coordinate, and at $e_i+e_j$ it has the value $u_i+u_j$.
The quadratic form $\sum_iu_ix_i\sigma_i=\sum_{i<j}(u_i+u_j)x_ix_j$ has the same values on $X_1$.
So it is the interpolant on $X_1$, by \cref{app:PE1:lem5}, and $C(H^\times)$ is its negative.
The form $e_3$ vanishes on $X_1$, whose points have at most two nonzero coordinates, so $C(e_3)=0$.

By \eqref{eq:PE1:CBA}, $B(f)$ is the affine function whose value at each point $z$ of the second layer is $-(f+b\,C(f))(z)/(b(b-1))$.
We compute these values.
At $z=e_i+t\,e_{i+1}$ the form $\sum_iu_ix_i^2\sigma_i$ equals $t\,u_i+t^2u_{i+1}$ and $C(H^\times)$ equals $-t(u_i+u_{i+1})$.
So $f+b\,C(f)$ equals $t\bigl((1-b)u_i+(t-b)u_{i+1}\bigr)$ there, and the required value is $Y_i$.
At $0$ and at $e_1$ the required value is $0$.
At $\mathbf 1$ the form equals $(s-1)\sum_iu_i$ and $C(H^\times)$ equals $-(s-1)\sum_iu_i$, so the required value is $(s-1)\sum_iu_i/b$.
For $f=e_3$ the required value is $0$ on $\mathcal Z$ and $-\binom s3/(b(b-1))$ at $\mathbf 1$.

An affine function $\beta_0+\sum_i\beta_ix_i$ has the value $\beta_0+\beta_i+t\,\beta_{i+1}$ at $e_i+t\,e_{i+1}$.
In case (A) this is $\zeta_i+t\zeta_{i+1}=Y_i$, and the value at $0$ is $\beta_0=0$.
In case (B) it is $\beta_0+Y_i+(1+t)\zeta_1/t=Y_i$, and the value at $e_1$ is $\beta_0+\beta_1=-(1+t)\zeta_1/t+\zeta_1+\zeta_1/t=0$.
In case (C) it is $\beta_0+Y_i-\beta_0=Y_i$, and the value at $\mathbf 1$ is
\[
\beta_0+\sum_i\beta_i=\beta_0\,\frac{1+t-s}{1+t}+\sum_i\zeta_i=\frac{s-1}{b}\sum_iu_i .
\]
The function in (ii) vanishes on $\mathcal Z$, where the sum of the coordinates is $1+t$, and at $\mathbf 1$ it equals $c_3(1+t-s)/(1+t)=-\binom s3/(b(b-1))$.
In each case the function has the required values on the second layer, which is unisolvent for affine functions, so it is $B(f)$.
\end{proof}

We now describe the residual matrix of \cref{app:PE1:lem4} for these choices.
By \cref{app:PE1:lem5} we may take $I_v=\{Q_1,\dots,Q_s,Q_y\}$ at every new point, so that the residual rows belong to the $k$ extra equations.
Write
\[
A^\times=C(H^\times)-B(H^\times),\qquad A_i=A(x_i^3)=-(1+a)\,x_i^2+\Bigl(a-\frac1b\Bigr)x_i
\]
for the polynomials $A$ of \eqref{eq:PE1:CBA}.
At a new point $v$ define the vectors
\begin{equation}\label{eq:PE1:ratios}
R_i(v)=\frac{\partial_{x_i}Q^\times(v)}{\partial_{x_i}Q_i(v)}\quad(1\le i\le s),\qquad
R_y(v)=\frac{1}{Q_y'(y_v)}\Bigl(\partial_yQ^\times(v)-\sum_{i=1}^{s}R_i(v)\,\partial_yQ_i(v)\Bigr)
\end{equation}
in $K^k$.
The denominators are not zero by \cref{app:PE1:lem5}.

\begin{lemma}\label{app:PE1:lem7}
Assume \eqref{eq:PE1:nonzero}, and let the data be one of the choices (A), (B), (C).
Let $\mathcal R$ be the following matrix.
Its rows are indexed by the pairs $(v,c)$ of a new point $v$ and an index $c\le k$, so that the rows of $v$ form a vector in $K^k$.
Its columns are of four kinds, and in each column the vector of the rows of $v$ is as stated, where $\mu$ runs over the $s+2$ functions $1,x_1,\dots,x_s,y$ and $\epsilon_1,\dots,\epsilon_k$ is the standard basis of $K^k$.
\begin{enumerate}[label=(\alph*)]
\item For each $c'\le k$ and each $\mu$: the vector $\mu(v)\,\epsilon_{c'}$.
\item For each $i\le s$ and each $\mu$: the vector $\mu(v)\,R_i(v)$.
\item For each $\mu$: the vector $\mu(v)\,R_y(v)$.
\item For each monomial $q$ of degree $d\le2$ in $x$: the vector $q(z_v)\,T_d(v)$, where
\begin{align*}
T_0&=\frac1y\Bigl(\frac1b\Bigl(A^\times-\sum_iR_i\,A_i\Bigr)-R_y\Bigr),\\
T_1&=\frac1y\Bigl(\frac1b\Bigl(-B(H^\times)-\Bigl(a-\frac1b\Bigr)\sum_iR_i\,x_i\Bigr)-R_y\Bigr),\\
T_2&=\frac1y\Bigl(-\frac{\beta_0}{b}-R_y\Bigr),
\end{align*}
all terms being evaluated at $v$.
Here $\beta_0\in K^k$ is the constant term of $B(H^\times)$; in the case (C) its first two components are given by \cref{app:PE1:lem6}(i), and its third component is $c_3$.
\end{enumerate}
Then the transported differential $\tau$ of the data is onto if and only if $\mathcal R$ has rank $k\abs N$, and the restriction of $\tau$ to the columns (C1) and (C2) is onto if and only if the columns (a), (b), (c) of $\mathcal R$ have rank $k\abs N$.
\end{lemma}

\begin{proof}
We apply \cref{app:PE1:lem4} with $I_v=\{Q_1,\dots,Q_s,Q_y\}$.
Fix $v$ and a component $Q^\times_c$ of $Q^\times$.
Since $\partial_{x_i}Q_j=0$ for $j\ne i$ and $Q_y$ does not depend on $x$, the relation $\nabla Q^\times_c=\sum_i\lambda_i\nabla Q_i+\lambda_y\nabla Q_y$ at $v$ reads
\[
\partial_{x_i}Q^\times_c=\lambda_i\,\partial_{x_i}Q_i\quad(1\le i\le s),\qquad\partial_yQ^\times_c=\sum_i\lambda_i\,\partial_yQ_i+\lambda_y\,Q_y' .
\]
So $\lambda_i$ and $\lambda_y$ are the components with index $c$ of $R_i(v)$ and $R_y(v)$.
The residual row $(v,c)$ is the row of $Q^\times_c$ at $v$ minus $R_i(v)_c$ times the row of $Q_i$ at $v$, for all $i$, minus $R_y(v)_c$ times the row of $Q_y$ at $v$.

A column (C2) belongs to an equation and to one of the monomials $y$, $yx_1$, \dots, $yx_s$, $y^2$, which we write as $y\mu$.
For the equation $Q^\times_{c'}$ the residual entry is $y_v\,\mu(v)$ if $c=c'$ and zero otherwise.
For the equation $Q_i$ it is $-y_v\,\mu(v)R_i(v)_c$, and for $Q_y$ it is $-y_v\,\mu(v)R_y(v)_c$.
In the transported column of $q$ the residual entry is, by \eqref{eq:PE1:tau-j} and \eqref{eq:PE1:tau-y},
\[
\frac1b\Bigl([A^\times_c\,q]_{\le2}-\sum_iR_i(v)_c\,[A_i\,q]_{\le2}\Bigr)(z_v)-R_y(v)_c\,q(z_v).
\]
We divide the rows of $v$ by $y_v$, which is $1$ or $b$, and change the sign of the columns that belong to the $Q_i$ and to $Q_y$.
This does not change the rank, and it gives the columns (a), (b), (c).
For a monomial $q$ of degree $d$ and a polynomial $f$ we have $[fq]_{\le2}=q\,[f]_{\le2-d}$.
The polynomial $C(H^\times)$ is a quadratic form by \cref{app:PE1:lem6}.
So the part of degree at most one of $A^\times$ is $-B(H^\times)$ and its constant term is $-\beta_0$, while the part of degree at most one of $A_i$ is $(a-1/b)x_i$ and its constant term is zero.
This gives the columns (d).
The two assertions on the rank are \cref{app:PE1:lem4}.
\end{proof}

For the choice (A) only the columns (a), (b), (c) will be used.
The matrix they form has $s^2+5s+4$ rows and $s^2+5s+6$ columns.
For the choices (B) and (C) the matrix $\mathcal R$ has $3(s^2+5s+4)/2$ rows and three more columns.

The rows of the pair points make up most of $\mathcal R$: there are $\binom s2$ pair points among the $(s^2+5s+4)/2$ new points.
They can be removed, because for each pair there are $k$ columns that vanish at all other pair points.
The idea is this.
At a pair point the vector $R_i$ is a fixed multiple of $u_i$, with one factor if $x_i$ is one of the two nonzero coordinates and another factor if it is not.
Adding a multiple of a column (a) makes the second factor zero.

\begin{proposition}\label{app:PE1:prop1}
Assume \eqref{eq:PE1:nonzero} and $a\ne2$, and put
\[
\kappa=\frac1{1-a}+\frac2a=\frac{2-a}{a(1-a)}\ne0 .
\]
Let the data be one of the choices (A), (B), (C), and let $\mathcal R$ be the matrix of \cref{app:PE1:lem7}, with the columns (d) left out in case (A).
For $i\ne j$ let $\gamma_{i\to j}$ be the following combination of columns of $\mathcal R$, written as a function of the new point with values in $K^k$:
\[
\gamma_{i\to j}=x_j\Bigl(R_i+\frac2a\,u_i\Bigr)\ \text{in cases (A), (B)},\qquad
\gamma_{i\to j}=x_j\Bigl(R_i+\Bigl(\frac2a\,u_i,\,-\frac1a\Bigr)\Bigr)\ \text{in case (C)}.
\]
It is the column (b) of $i$ and $\mu=x_j$ plus a combination of the columns (a) with $\mu=x_j$.
In the cases (B) and (C) let, for $i<j$, $\gamma_{ij}=x_ix_j\,T_2$ be the column (d) of the monomial $q=x_ix_j$.
We call $\gamma_{i\to j}$, $\gamma_{j\to i}$ and, when $k=3$, $\gamma_{ij}$ the pair columns of $\{i,j\}$.
\begin{enumerate}[label=(\roman*)]
\item At the pair point $(e_v+e_w,1)$ and for an index $m$,
\[
R_m=\frac{u_m}{1-a}\ \text{ if }m\in\{v,w\},\qquad R_m=-\frac{2\,u_m}{a}\ \text{ if }m\notin\{v,w\}
\]
in the cases (A) and (B).
In the case (C) the first two components of $R_m$ are given by the same formulas, and the third component is $0$ if $m\in\{v,w\}$ and $1/a$ if $m\notin\{v,w\}$.
\item The pair columns of $\{i,j\}$ vanish at every pair point other than $(e_i+e_j,1)$.
Write $\theta=(\theta_1,\theta_2,\theta_3)$ for the vector $T_2(e_i+e_j,1)$ when $k=3$.
At $(e_i+e_j,1)$ the values of the pair columns form the square matrix
\[
\Pi_{ij}=\bigl(\kappa u_i\ \big|\ \kappa u_j\bigr),\qquad
\Pi_{ij}=\bigl(\kappa u_i\ \big|\ \kappa u_j\ \big|\ \theta\bigr),\qquad
\Pi_{ij}=\begin{pmatrix}\kappa&\kappa&\theta_1\\ \kappa w_i&\kappa w_j&\theta_2\\ -1/a&-1/a&\theta_3\end{pmatrix}
\]
of size $k$ in the cases (A), (B), (C) respectively.
\item In the case (C) the components $\theta_1$ and $\theta_3$ do not depend on the pair, and
\[
\det\Pi_{ij}=\kappa^2\,(w_j-w_i)\,q_*,\qquad q_*=\theta_3+\frac{\theta_1}{a\,\kappa}.
\]
So in this case all $\Pi_{ij}$ are invertible if and only if the $w_i$ are distinct and the single scalar $q_*$ is not zero.
\item Suppose that all $\Pi_{ij}$ are invertible.
Replace the columns (b) of $i$ and $\mu=x_j$, for $i\ne j$, by the columns $\gamma_{i\to j}$; this does not change the rank.
Order the rows so that those of the pair points come first, and the columns so that the pair columns come first.
Then
\[
\mathcal R=\begin{pmatrix}\Pi&\mathcal R'\\ \mathcal R''&\mathcal R^\circ\end{pmatrix},\qquad\Pi=\diag(\Pi_{ij})_{i<j},
\]
and
\[
\rank\mathcal R=k\binom s2+\rank Z,\qquad Z=\mathcal R^\circ-\mathcal R''\,\Pi^{-1}\,\mathcal R' .
\]
The matrix $Z$ has $k(3s+2)$ rows and $k(3s+3)$ columns, and $\mathcal R$ has full row rank if and only if $Z$ has full row rank.
\end{enumerate}
\end{proposition}

The rows of $Z$ belong to the $3s+2$ new points that are not pair points: the points $0$, $e_i$, $a\,e_i$ of the first layer and the $s+1$ points of the second layer.
Its columns belong to the columns of $\mathcal R$ that are not pair columns.
These are all columns (a) and (c), the columns (b) of $i$ with $\mu\in\{1,x_i,y\}$, and, for $k=3$, the columns (d) of the monomials $1$, $x_i$ and $x_i^2$.

\begin{proof}
(i) On the first layer $y=1$ and $y^2-y=0$, so that $\partial_{x_m}Q^\times=\partial_m\bigl(H^\times+C(H^\times)\bigr)$ there.
For the components of the form \eqref{eq:PE1:Hx} we have, by \cref{app:PE1:lem6},
\[
\partial_m\Bigl(\sum_iu_ix_i^2\sigma_i\Bigr)=2u_mx_m\sigma_m+\sum_{i\ne m}u_ix_i^2,\qquad
\partial_m\Bigl(\sum_iu_ix_i\sigma_i\Bigr)=u_m\sigma_m+\sum_{i\ne m}u_ix_i .
\]
At $e_v+e_w$ and for $m=v$ we have $x_m=\sigma_m=1$, and the difference of the two expressions is $2u_v+u_w-(u_v+u_w)=u_v$.
For $m\notin\{v,w\}$ we have $x_m=0$ and $\sigma_m=2$, and the difference is $(u_v+u_w)-(2u_m+u_v+u_w)=-2u_m$.
By \cref{app:PE1:lem5} the denominator $\partial_{x_m}Q_m$ is $1-a$ in the first case and $a$ in the second.
In the case (C) the third component of $H^\times+C(H^\times)$ is $e_3$, and $\partial_me_3$ is the sum of the products $x_ix_j$ with $i<j$ both different from $m$.
At $e_v+e_w$ this sum is $0$ if $m\in\{v,w\}$ and $1$ otherwise.

(ii) The function $x_j$ vanishes at $e_v+e_w$ unless $j\in\{v,w\}$.
If $i\notin\{v,w\}$, the factor of $x_j$ in $\gamma_{i\to j}$ vanishes at $e_v+e_w$ by (i).
So $\gamma_{i\to j}$ vanishes at $e_v+e_w$ unless $\{i,j\}=\{v,w\}$.
At $e_i+e_j$ the function $x_j$ is $1$ and, by (i), the factor is $u_i/(1-a)+2u_i/a=\kappa u_i$, with the third component $-1/a$ in the case (C).
The column $\gamma_{ij}=x_ix_jT_2$ vanishes at every pair point other than $e_i+e_j$, because $x_ix_j$ does.

(iii) By \cref{app:PE1:lem7}, $T_2=-\beta_0/b-R_y$ at a point of the first layer.
There $\partial_yQ^\times=C(H^\times)+B(H^\times)$ and $\partial_yQ_m=C(x_m^3)+B(x_m^3)$, which is $1/b-1$ where $x_m=1$ and $0$ where $x_m=0$.
So at $e_i+e_j$, by \eqref{eq:PE1:ratios} and (i),
\[
(1-b)\,R_y=C(H^\times)+B(H^\times)-\Bigl(\frac1b-1\Bigr)(R_i+R_j),
\]
where $C(H^\times)$ has the components $-(u_i+u_j)$ and $0$, the vector $R_i+R_j$ has the components $(u_i+u_j)/(1-a)$ and $0$, and $B(H^\times)=\beta_0+\beta_i+\beta_j$.
In the first component $u_m=1$ for all $m$.
Then $Y_m$, $\zeta_m$ and $\beta_m$ have a first component that is the same for all $m$, by \cref{app:PE1:lem6}, and the third component of $\beta_m$ is $-c_3/(1+t)$ for all $m$.
So the first and the third component of $R_y$, and of $\theta=T_2$, at $e_i+e_j$ do not depend on the pair.
Expanding the determinant of $\Pi_{ij}$ along its first row gives
\[
\kappa\Bigl(\kappa w_j\theta_3+\frac{\theta_2}{a}\Bigr)-\kappa\Bigl(\kappa w_i\theta_3+\frac{\theta_2}{a}\Bigr)+\theta_1\Bigl(-\frac{\kappa w_i}{a}+\frac{\kappa w_j}{a}\Bigr)
=\kappa^2(w_j-w_i)\Bigl(\theta_3+\frac{\theta_1}{a\kappa}\Bigr).
\]

(iv) The replacement adds to a column (b) a combination of columns (a), and different pairs $(i,j)$ use different columns (b), so it is an invertible column operation.
By (ii) the pair columns, restricted to the rows of the pair points, form the block diagonal matrix $\Pi$.
If $\Pi$ is invertible, block elimination gives
\[
\begin{pmatrix}I&0\\-\mathcal R''\Pi^{-1}&I\end{pmatrix}\begin{pmatrix}\Pi&\mathcal R'\\ \mathcal R''&\mathcal R^\circ\end{pmatrix}=\begin{pmatrix}\Pi&\mathcal R'\\0&Z\end{pmatrix},
\]
so the rank of $\mathcal R$ is the size $k\binom s2$ of $\Pi$ plus the rank of $Z$.
The number of new points that are not pair points is $(L+s+1)-\binom s2=3s+2$.
In case (A) the matrix $\mathcal R$ has $(s+3)(s+2)$ columns, of which $s(s-1)$ are pair columns, and $6s+6$ remain.
In the cases (B) and (C) it has $(s+4)(s+2)+L$ columns, of which $3\binom s2$ are pair columns, and $9s+9$ remain.
The matrix $\mathcal R$ has full row rank $k\abs N$ if and only if $Z$ has rank $k\abs N-k\binom s2=k(3s+2)$.
\end{proof}

\Cref{app:PE1:prop1} is valid in every characteristic, under the stated conditions on the parameters.
It gives a criterion in terms of a matrix of linear size.
It does not say that this matrix has full row rank for a general choice of the parameters.
For the finitely many values of $s$ in \cref{sec:app:PE1:certificates} this is verified by computation, and for all large $s$ it is the subject of the other parts of this appendix.
In the case (C) with $s$ even and $K$ of characteristic two, the matrices $\Pi_{ij}$ are never invertible.
Indeed $s$ and $\binom s3$ are then zero in $K$.
The formulas of \cref{app:PE1:lem6} give $c_3=0$ and, in the first component, $\beta_0=0$ and $\beta_i+\beta_j=2\zeta_i=0$.
In the formula for $(1-b)R_y$ in the proof of part (iii) all terms of the first and of the third component then vanish, so $\theta_1=\theta_3=0$ and $q_*=0$.
So the choice (C) cannot be used with this elimination in characteristic two when $s$ is even.
The certificates below use the choice (B) in characteristic two and for a few other small primes.

\subsubsection{Certificates and starting configurations}\label{sec:app:PE1:certificates}

The induction needs starting cases, and for a finite range of embedding dimensions the steps themselves are verified one at a time.
Both are done by exact computation.
This subsection says what is computed, what the results are, and what they prove.
The outcome is \cref{app:PE1:start}, and the certified cases are listed in \cref{tab:PE1:direct,tab:PE1:steps2,tab:PE1:steps3}.

There are two sorts of certificates.
A direct certificate belongs to a pair $(e,g)$ and proves that the criterion holds for this pair in every characteristic.
A step certificate belongs to a row $k$ and an old embedding dimension $s$, and proves that in every characteristic the hypothesis of \cref{app:PE1:induction} on the transported differential holds for one of the choices (A), (B), (C) of \cref{sec:app:PE1:families}.
All certificates have the same shape.
The statement to be proved is that in every characteristic there are data for which a certain matrix has full row rank.

An integer witness consists of data with integer coordinates, of a square submatrix of the matrix in question that contains all its rows, and of the determinant of this submatrix, computed exactly.
From these one computes a positive integer $B$, which we call the excluded integer of the witness.
It has the following property: for every prime $p$ that does not divide $B$, the data reduced modulo $p$ are admissible and the matrix formed from them over $\F_p$ has full row rank.
Since $B\ne0$, the same holds over $\Q$.

A certificate contains two integer witnesses.
Let $\mathfrak g$ be the greatest common divisor of their excluded integers.
A prime that does not divide $\mathfrak g$ fails to divide one of the excluded integers.
The certificate contains the factorization of $\mathfrak g$ into primes.
For each prime $p$ that divides $\mathfrak g$ it contains a finite-field witness: data over a finite field of characteristic $p$, and a set of columns of the matrix, as many as it has rows, that are linearly independent over this field.
The field is $\F_p$ or a quotient $\F_p[\omega]/(f)$ by an irreducible polynomial $f$ that is part of the certificate.

A certificate of this shape proves the statement in every characteristic: in characteristic zero by any of its integer witnesses, in a characteristic $p$ that does not divide $\mathfrak g$ by an integer witness reduced modulo $p$, and in a characteristic $p$ that divides $\mathfrak g$ by the finite-field witness.
It proves nothing about other values of $e$ or $s$, and it does not say that the matrix has full row rank for a general choice of the data.

The property of the excluded integer is obtained in the same way in all cases.
The matrix is built from the data by additions, multiplications, and divisions by finitely many quantities: determinants of evaluation matrices, values of derivatives that are used as pivots, the parameters in \eqref{eq:PE1:nonzero}, and determinants of the matrices $\Pi_{ij}$ of \cref{app:PE1:prop1}.
Each of these quantities is a rational number whose numerator and denominator divide $B$.
So if $p$ does not divide $B$, the construction can be carried out with the data reduced modulo $p$, and it gives the reduction modulo $p$ of the rational matrix.
The determinant of the selected square submatrix is a rational number whose numerator and denominator also divide $B$, so it is a unit modulo $p$.
We now describe the matrices and the excluded integers for each kind of certificate.

\paragraph{Direct certificates in full form.}
These are used for $e\le6$.
The data are a choice $\mathcal B_3$ of selected cubics, which is the same for all witnesses of the certificate, and a configuration $X$ with integer coordinates.
One computes an integer $d\ne0$ and an integer matrix $W$ with $E_{\mathcal B}(X)\,W=d\,I$, and the integer matrix $T^\circ=W\,E_{\mathcal O}(X)$, so that $T=T^\circ/d$.
The matrix
\[
N_{(j,k),(a,i)}=W_{k,a}\Bigl(d\,\partial_im_j(x_a)-\sum_{m\in\mathcal B}T^\circ_{m,j}\,\partial_im(x_a)\Bigr)
\]
has integer entries, and by \eqref{eq:src:15.2} the point-kernel matrix is $J=N/d^2$.
The witness names $gl$ columns of $N$.
From the square matrix formed by these columns one removes the greatest common divisor of each row and then of each column.
Let $\varsigma$ be the product of the removed divisors and let $\nu$ be the determinant of the matrix that is left, so that the determinant of the selected submatrix of $N$ is $\varsigma\nu$.
The excluded integer is $B=\abs{d\,\varsigma\,\nu}$.
If $p$ does not divide $B$, then $E_{\mathcal B}$ is invertible modulo $p$, the reduction of $N/d^2$ is the point-kernel matrix of the reduced configuration, and it has a nonzero minor of size $gl$.
A finite-field witness consists of a configuration over the field and of $gl$ columns of $J$; one computes $J$ over the field by \eqref{eq:src:15.2} and verifies by Gaussian elimination that these columns are linearly independent.

\paragraph{Direct certificates in compressed form.}
For $e\ge7$ the minors of size $gl$ of $J$ are large, and the integer witnesses use a smaller matrix.
It is obtained from $J$ by an elimination at the last $g$ points, of the same kind as in \cref{app:PE1:lem4}.

\begin{lemma}\label{app:PE1:lem8}
Let $X$ be a configuration in $K^e$ and $\mathcal B_3$ a choice of selected cubics such that $E_{\mathcal B}(X)$ is invertible.
Suppose that the points are numbered so that the matrix $E_0$ of the values of the $L_0$ lower monomials at the first $L_0$ points is invertible.
Let $A_0$ be the matrix of the values of the lower monomials at the last $g$ points, and put
\[
Z_0=\bigl(-A_0E_0^{-1}\ \big|\ I_g\bigr),
\]
a matrix with $g$ rows, indexed by $h=1,\dots,g$, and $n$ columns, indexed by the points.
\begin{enumerate}[label=(\roman*)]
\item The point-kernel matrix $J$ is onto if and only if the matrix $J'$ with rows $(j,h)$, columns $(a,i)$ and entries
\[
J'_{(j,h),(a,i)}=(Z_0)_{h,a}\,\partial_iF_j(x_a)
\]
is onto.
\item Suppose that for each $h$ the matrix $(\partial_iF_j(x_{L_0+h}))_{j,i}$ of the gradients of the relations at the point $x_{L_0+h}$ has rank $e$, and let $r_h$ be a set of $e$ relations whose gradients at this point are linearly independent.
For $j\notin r_h$ write $\nabla F_j(x_{L_0+h})=\sum_{j'\in r_h}c_{h,j,j'}\nabla F_{j'}(x_{L_0+h})$.
Let $\mathcal R^{\mathrm{dir}}$ be the matrix with rows $(j,h)$, $j\notin r_h$, with columns $(a,i)$, $a\le L_0$, and with entries
\[
(Z_0)_{h,a}\Bigl(\partial_iF_j(x_a)-\sum_{j'\in r_h}c_{h,j,j'}\,\partial_iF_{j'}(x_a)\Bigr).
\]
Then the rank of $J$ is $eg$ plus the rank of $\mathcal R^{\mathrm{dir}}$, and $J$ is onto if and only if $\mathcal R^{\mathrm{dir}}$ has full row rank.
The matrix $\mathcal R^{\mathrm{dir}}$ has $(l-e)g$ rows and $eL_0$ columns.
On the $k$th extra cubic row it has $kg$ rows.
\end{enumerate}
\end{lemma}

\begin{proof}
(i) Let $W'$ be the matrix of the bottom $g$ rows of $E^{-1}$, those indexed by the selected cubics.
Since $E^{-1}E=I$, the matrix $W'$ annihilates the $L_0$ columns of $E$ that belong to the lower monomials.
These columns form the matrix with the blocks $E_0$ and $A_0$, and $Z_0$ annihilates them too, because $-A_0E_0^{-1}E_0+A_0=0$.
Both $W'$ and $Z_0$ have rank $g$, so the kernel of each has dimension $n-g=L_0$ and is spanned by these $L_0$ independent columns.
Two surjective linear maps from $K^n$ to $K^g$ with the same kernel differ by an automorphism of $K^g$: there is an invertible matrix $M$ with $W'=MZ_0$.
Then $J_{(j,k),(a,i)}=\sum_hM_{k,h}\,J'_{(j,h),(a,i)}$, so $J$ and $J'$ have the same rank.

(ii) For $a=L_0+h'$ we have $(Z_0)_{h,a}=1$ if $h=h'$ and $0$ otherwise.
So the columns of $J'$ that belong to the point $x_{L_0+h}$ are zero outside the rows $(j,h)$, where they form the matrix of the gradients of the relations at this point.
For each $h$ and each $j\notin r_h$ subtract from the row $(j,h)$ the rows $(j',h)$, $j'\in r_h$, with the coefficients $c_{h,j,j'}$.
After this the rows $(j,h)$ with $j\notin r_h$ vanish in the columns of the last $g$ points, and on the columns of the first $L_0$ points they are the rows of $\mathcal R^{\mathrm{dir}}$.
In the columns of $x_{L_0+h}$ the rows $(j',h)$, $j'\in r_h$, form an invertible matrix of size $e$, and for different $h$ these blocks lie in disjoint rows and columns.
Hence the rank of $J'$ is $eg$ plus the rank of $\mathcal R^{\mathrm{dir}}$.
The matrix $J'$ has $gl$ rows, so it is onto if and only if $\mathcal R^{\mathrm{dir}}$ has rank $(l-e)g$.
\end{proof}

An integer witness in compressed form consists of the selected cubics, of an integer configuration ordered as in \cref{app:PE1:lem8}, of the sets $r_h$, and of $(l-e)g$ columns of $\mathcal R^{\mathrm{dir}}$.
All computations are carried out with integers: the inverses of $E_0$, of $E_{\mathcal B}(X)$ and of the matrices of the gradients indexed by $r_h$ are represented by integer matrices and integer denominators, and the relations $F_j$ by integer multiples without common factor.
This multiplies each row of $\mathcal R^{\mathrm{dir}}$ by a nonzero integer.
The excluded integer $B$ is the absolute value of the product of the following integers: the denominator $d$ of $T$, which is the product of the denominators of the inverses of $E_0$ and of the complementary block of $E_{\mathcal B}(X)$; for each $h$, the denominator of the inverse of the matrix of gradients indexed by $r_h$ and the greatest common divisors removed from its rows; the greatest common divisors removed from the rows and columns of the selected square submatrix; and the determinant of the submatrix that is left.
Every prime factor of the integers by which the rows of $\mathcal R^{\mathrm{dir}}$ were multiplied divides this product.
So for a prime $p$ that does not divide $B$, the hypotheses of \cref{app:PE1:lem8} hold modulo $p$ and $\mathcal R^{\mathrm{dir}}$ has full row rank modulo $p$.
The finite-field witnesses of these certificates are of the same kind as for the full form: a configuration and $gl$ independent columns of $J$.

\paragraph{Step certificates.}
There are four kinds.
In all of them the data of an integer witness are integers $a$, $b$ and integer vectors $u_i$, or integers $w_i$ in the case (C), and the matrix is one of those described in \cref{sec:app:PE1:families}.
\begin{enumerate}[label=(\arabic*)]
\item For $k=2$, the choice (A) and the matrix formed by the columns (a), (b), (c) of $\mathcal R$ in \cref{app:PE1:lem7}.
It has $s^2+5s+4$ rows.
\item For $k=2$, the choice (A) and the matrix $Z$ of \cref{app:PE1:prop1}.
It has $6s+4$ rows.
\item For $k=3$, the choice (B) and the matrix $\mathcal R$ of \cref{app:PE1:lem7}.
It has $3(s^2+5s+4)/2$ rows.
\item For $k=3$, the choice (C) and the matrix $Z$ of \cref{app:PE1:prop1}.
It has $9s+6$ rows.
\end{enumerate}
The entries of these matrices are rational numbers.
The witness names as many columns as there are rows.
In the square matrix formed by these columns each row is multiplied by the least common denominator of its entries; then the greatest common divisors of the rows and of the columns are removed, and the determinant of the integer matrix that is left is computed.
The excluded integer $B$ is the absolute value of the product of the following integers: the seven integers in \eqref{eq:PE1:nonzero}; the row denominators; the removed divisors; the determinant; and in addition, for the kinds (2) and (4), the integer $2-a$ and the numerators and denominators of the determinants of all the matrices $\Pi_{ij}$, and for the kind (4) the integers $1+t$ and $1+t-s$.
By \cref{app:PE1:lem5} all the derivatives that are inverted in \eqref{eq:PE1:ratios} are products of integers in \eqref{eq:PE1:nonzero}.
So for a prime $p$ that does not divide $B$ the reduced parameters satisfy the hypotheses of \cref{app:PE1:lem7}, and of \cref{app:PE1:prop1} for the kinds (2) and (4), and the reduced matrix has full row rank.
By these two results the transported differential of the reduced data is then onto; for $k=2$ already its restriction to the columns (C1) and (C2) is.

A finite-field witness of a step certificate consists of the field, of parameters $a$, $b$, $u_i$ or $w_i$ in it, and of a set of columns.
One forms the matrix over the field by the same formulas, which requires that the parameters satisfy \eqref{eq:PE1:nonzero} and the further conditions of \cref{app:PE1:prop1} in the field, and one verifies by Gaussian elimination that the named columns are linearly independent.
In the certificates of the kind (4) the finite-field witnesses of some primes use the choice (B) and the matrix $\mathcal R$ of the kind (3) instead.
This is permitted, because \cref{app:PE1:induction} asks for one admissible choice of data in each characteristic.

\begin{theorem}\label{app:PE1:start}
\begin{enumerate}[label=(\roman*)]
\item The statement $\mathcal P_{e,2}$ holds over every algebraically closed field for $3\le e\le60$.
\item The statement $\mathcal P_{e,3}$ holds over every algebraically closed field for $3\le e\le36$.
\end{enumerate}
\end{theorem}

The proof is by the certificates of \cref{tab:PE1:direct,tab:PE1:steps2,tab:PE1:steps3}.
For three entries of \cref{tab:PE1:direct} the certificate files are not part of the source package that accompanies the paper; for these cases see \cref{app:PE1:gap1}.

\begin{proof}
By \cref{app:PE1:lem2} it suffices to prove each statement in characteristic zero and in every prime characteristic.

Each line of \cref{tab:PE1:direct} is a direct certificate for the pair $(e,g)$ of that line.
As explained above, it shows that in every characteristic there is a configuration at which $E_{\mathcal B}$ is invertible and $J$ is onto, where \cref{app:PE1:lem8} is used for the integer witnesses in compressed form.
So the criterion holds for $(e,g)$ in every characteristic.
The lines with $g=C_e-e-2$ give $\mathcal P_{e,2}$ for $3\le e\le18$, and the lines with $g=C_e-e-3$ give $\mathcal P_{e,3}$ for $3\le e\le16$.

Each line of \cref{tab:PE1:steps2} is a step certificate for $k=2$ and the old embedding dimension $s$ of that line, with $16\le s\le59$.
It shows that in every characteristic there are parameters, in the prime field or in a finite field, for which the restriction to the columns (C1) and (C2) of the transported differential of the choice (A) is onto.
An algebraically closed field $K$ of that characteristic contains the field of the parameters, and the rank of a matrix does not change under an extension of the field.
So the hypothesis of \cref{app:PE1:cor1} holds over $K$ for every $s$ from $16$ to $59$.
Since $\mathcal P_{16,2}$ holds over $K$, \cref{app:PE1:cor2} gives $\mathcal P_{e,2}$ over $K$ for $16\le e\le60$.
This proves (i).

Each line of \cref{tab:PE1:steps3} is a step certificate for $k=3$ and the old embedding dimension $s$ of that line, with $16\le s\le35$.
In the same way it shows that the transported differential of the choice (B) or (C) is onto for suitable parameters in every algebraically closed field.
Since $\mathcal P_{16,3}$ holds, \cref{app:PE1:induction,app:PE1:cor2} give $\mathcal P_{e,3}$ for $16\le e\le36$.
This proves (ii).
\end{proof}

\begin{table}[p]
\centering
\caption{Direct certificates on the second and the third extra cubic row. The column $gl$ is the rank to be reached by the point-kernel matrix $J$. The form is f for the full form and c for the compressed form of \cref{app:PE1:lem8}. The size is the size of the square integer matrices whose determinants are computed: $gl$ in the full form and $(l-e)g$ in the compressed form. The bits are the lengths in binary digits of the two determinants. The last column lists the primes that divide the greatest common divisor of the excluded integers; for each of them the certificate contains a finite-field witness. For the entries marked $\dagger$ see \cref{app:PE1:gap1}.}\label{tab:PE1:direct}
\small
\begin{tabular}{@{}rrrcrr>{\raggedright\arraybackslash}p{6.1cm}@{}}
\toprule
$e$ & $g$ & $gl$ & form & size & bits & primes with a finite-field witness\\
\midrule
\multicolumn{7}{@{}l}{second extra cubic row, $g=C_e-e-2$}\\
\midrule
$3$ & $5$ & $25$ & f & $25$ & $205$, $532$ & 2, 3, 5, 7 \\
$4$ & $14$ & $84$ & f & $84$ & $7234$, $6416$ & 2, 3, 5 \\
$5$ & $28$ & $196$ & f & $196$ & $38\,427$, $42\,427$ & 2, 3, 5 \\
$6$ & $48$ & $384$ & f & $384$ & $152\,624$, $157\,550$ & 2, 3 \\
$7$ & $75$ & $675$ & c & $150$ & $27\,007$, $26\,998$ & 2, 3, 5, 7, 11, 13, 17, 19, 23, 37, 41, 43, 61, 71, 73, 83, 103, 127, 137, 211, 331, 373, 379, 397, 797, 1877 \\
$8$ & $110$ & $1100$ & c & $220$ & $356$, $730$ & 2, 3, 5 \\
$9$ & $154$ & $1694$ & c & $308$ & $558$, $1110$ & 2, 3, 5 \\
$10$ & $208$ & $2496$ & c & $416$ & $746$, $1441$ & 2, 3, 5 \\
$11$ & $273^\dagger$ & $3549$ & c & $546$ & $1062$, $2045$ & 2, 3, 5, 7, 13 \\
$12$ & $350$ & $4900$ & c & $700$ & $1339$, $2695$ & 2, 3, 5, 7, 13, 17 \\
$13$ & $440$ & $6600$ & c & $880$ & $3279$, $3329$ & 2, 3, 5, 7, 13, 17, 23, 41, 43, 67 \\
$14$ & $544$ & $8704$ & c & $1088$ & $2162$, $4175$ & 2, 3, 5, 7, 11, 13, 17, 37 \\
$15$ & $663$ & $11\,271$ & c & $1326$ & $2581$, $5292$ & 2, 3, 5, 7, 17, 23 \\
$16$ & $798$ & $14\,364$ & c & $1596$ & $3186$, $6334$ & 2, 3, 5, 7, 17 \\
$17$ & $950$ & $18\,050$ & c & $1900$ & $3806$, $7608$ & 2, 3, 5, 7, 11, 13, 23, 29 \\
$18$ & $1120$ & $22\,400$ & c & $2240$ & $4473$, $9306$ & 2, 3, 5, 7, 11, 17 \\
\midrule
\multicolumn{7}{@{}l}{third extra cubic row, $g=C_e-e-3$}\\
\midrule
$3$ & $4$ & $24$ & f & $24$ & $368$, $168$ & 2, 3, 5 \\
$4$ & $13$ & $91$ & f & $91$ & $6846$, $5317$ & 2, 3 \\
$5$ & $27$ & $216$ & f & $216$ & $40\,246$, $36\,999$ & 2, 3 \\
$6$ & $47$ & $423$ & f & $423$ & $170\,366$, $162\,731$ & 2, 3 \\
$7$ & $74$ & $740$ & c & $222$ & $41\,555$, $37\,888$ & 2, 3, 5, 7, 11, 13, 17, 19, 23, 29, 31, 37, 41, 43, 47, 59, 79, 83, 139, 349, 367, 449, 809 \\
$8$ & $109^\dagger$ & $1199$ & c & $327$ & $2732$, $1264$ & 2, 3, 5, 7, 11, 17 \\
$9$ & $153$ & $1836$ & c & $459$ & $2913$, $3920$ & 2, 3, 5, 7, 11, 13, 17, 19, 29 \\
$10$ & $207^\dagger$ & $2691$ & c & $621$ & $2956$, $5683$ & 2, 3, 5, 7, 11, 13, 53, 61, 131 \\
$11$ & $272$ & $3808$ & c & $816$ & $3920$, $7490$ & 2, 3, 5, 7, 11, 13, 17, 23, 29, 37, 43, 47, 53 \\
$12$ & $349$ & $5235$ & c & $1047$ & $8125$, $8921$ & 2, 3, 5, 7, 11, 13, 17, 23, 29, 31, 41, 43, 47, 71, 89 \\
$13$ & $439$ & $7024$ & c & $1317$ & $3916$, $9713$ & 2, 3, 5, 7, 11, 13, 17, 23, 29 \\
$14$ & $543$ & $9231$ & c & $1629$ & $13\,868$, $23\,505$ & 2, 3, 5, 7, 11, 13, 17, 19, 23, 29, 31, 37, 41, 43, 47, 53, 59, 61, 71, 79, 83, 103, 109, 113, 131, 149, 163, 181, 193, 211, 223, 277, 587, 6329 \\
$15$ & $662$ & $11\,916$ & c & $1986$ & $6100$, $18\,546$ & 2, 3, 5, 7, 11, 13, 17, 19, 23, 31, 37, 43, 59 \\
$16$ & $797$ & $15\,143$ & c & $2391$ & $16\,393$, $16\,677$ & 2, 3, 5, 7, 11, 13, 17, 19, 23, 29, 37, 47, 53, 109, 229, 457 \\
\bottomrule
\end{tabular}
\end{table}

\begin{table}[p]
\centering
\caption{Step certificates for $k=2$ and the choice (A). For each old embedding dimension $s$ the table gives the kind of matrix, f for the columns (a), (b), (c) of $\mathcal R$ with $s^2+5s+4$ rows and r for the reduced matrix $Z$ with $6s+4$ rows; the number of rows; the lengths in binary digits of the two determinants; the number of primes that divide the greatest common divisor of the excluded integers; and the largest of these primes.}\label{tab:PE1:steps2}
\small
\setlength{\tabcolsep}{4pt}
\begin{tabular}{@{}rcrrrr@{\qquad\quad}rcrrrr@{}}
\toprule
$s$ & kind & rows & bits & primes & largest & $s$ & kind & rows & bits & primes & largest\\
\midrule
$16$ & f & $340$ & $6155$, $8711$ & $10$ & $31$ & $38$ & r & $232$ & $17\,280$, $21\,636$ & $12$ & $37$ \\
$17$ & f & $378$ & $7996$, $11\,599$ & $12$ & $37$ & $39$ & f & $1720$ & $70\,382$, $112\,221$ & $30$ & $163$ \\
$18$ & f & $418$ & $8519$, $13\,461$ & $13$ & $47$ & $40$ & f & $1804$ & $78\,317$, $112\,614$ & $33$ & $167$ \\
$19$ & f & $460$ & $10\,596$, $15\,653$ & $14$ & $59$ & $41$ & r & $250$ & $19\,912$, $25\,132$ & $12$ & $37$ \\
$20$ & f & $504$ & $12\,090$, $15\,933$ & $16$ & $61$ & $42$ & r & $256$ & $20\,913$, $26\,135$ & $14$ & $43$ \\
$21$ & f & $550$ & $13\,031$, $20\,304$ & $17$ & $109$ & $43$ & r & $262$ & $22\,224$, $27\,627$ & $13$ & $41$ \\
$22$ & f & $598$ & $16\,041$, $23\,056$ & $19$ & $151$ & $44$ & r & $268$ & $23\,176$, $28\,894$ & $16$ & $89$ \\
$23$ & f & $648$ & $17\,334$, $25\,939$ & $18$ & $103$ & $45$ & r & $274$ & $24\,190$, $29\,923$ & $15$ & $331$ \\
$24$ & f & $700$ & $16\,795$, $26\,490$ & $20$ & $113$ & $46$ & r & $280$ & $25\,400$, $31\,064$ & $15$ & $47$ \\
$25$ & f & $754$ & $22\,098$, $32\,671$ & $20$ & $151$ & $47$ & r & $286$ & $26\,361$, $32\,989$ & $14$ & $43$ \\
$26$ & f & $810$ & $24\,551$, $36\,567$ & $20$ & $73$ & $48$ & r & $292$ & $26\,946$, $33\,807$ & $16$ & $97$ \\
$27$ & f & $868$ & $24\,576$, $39\,279$ & $23$ & $113$ & $49$ & r & $298$ & $28\,902$, $35\,939$ & $15$ & $47$ \\
$28$ & f & $928$ & $29\,530$, $43\,504$ & $23$ & $137$ & $50$ & r & $304$ & $29\,733$, $37\,645$ & $15$ & $47$ \\
$29$ & f & $990$ & $32\,986$, $48\,873$ & $25$ & $173$ & $51$ & r & $310$ & $31\,078$, $38\,965$ & $17$ & $307$ \\
$30$ & f & $1054$ & $33\,813$, $49\,622$ & $31$ & $271$ & $52$ & r & $316$ & $32\,318$, $40\,148$ & $16$ & $53$ \\
$31$ & f & $1120$ & $39\,082$, $59\,332$ & $24$ & $89$ & $53$ & r & $322$ & $33\,758$, $41\,779$ & $15$ & $47$ \\
$32$ & f & $1188$ & $42\,729$, $60\,005$ & $29$ & $193$ & $54$ & r & $328$ & $34\,500$, $43\,308$ & $16$ & $53$ \\
$33$ & f & $1258$ & $44\,303$, $68\,284$ & $28$ & $139$ & $55$ & r & $334$ & $36\,152$, $45\,142$ & $16$ & $53$ \\
$34$ & f & $1330$ & $51\,004$, $76\,403$ & $28$ & $193$ & $56$ & r & $340$ & $37\,528$, $46\,791$ & $16$ & $53$ \\
$35$ & f & $1404$ & $52\,663$, $82\,750$ & $36$ & $257$ & $57$ & r & $346$ & $38\,871$, $48\,495$ & $16$ & $53$ \\
$36$ & f & $1480$ & $50\,884$, $87\,277$ & $36$ & $199$ & $58$ & r & $352$ & $39\,816$, $49\,864$ & $17$ & $59$ \\
$37$ & r & $226$ & $16\,549$, $20\,636$ & $11$ & $31$ & $59$ & r & $358$ & $41\,309$, $51\,894$ & $16$ & $53$ \\
\bottomrule
\end{tabular}
\end{table}

\begin{table}[p]
\centering
\caption{Step certificates for $k=3$. For each old embedding dimension $s$ the table gives the choice of the layers used by the integer witnesses, the number of rows of the matrix, which is $\mathcal R$ with $3(s^2+5s+4)/2$ rows for (B) and $Z$ with $9s+6$ rows for (C), the lengths in binary digits of the two determinants, and the primes that divide the greatest common divisor of the excluded integers. In the lines with the choice (C) the finite-field witnesses use the choice (B) for the primes $2,5,31$ at $s=32$, for $2,11,31$ at $s=33$, for $2,11,17$ at $s=34$, and for $2,5,7,11,17$ at $s=35$.}\label{tab:PE1:steps3}
\small
\begin{tabular}{@{}rcrr>{\raggedright\arraybackslash}p{6.4cm}@{}}
\toprule
$s$ & choice & rows & bits & primes with a finite-field witness\\
\midrule
$16$ & (B) & $510$ & $10\,198$, $12\,544$ & 2, 3, 5, 7, 11, 17, 19 \\
$17$ & (B) & $567$ & $12\,236$, $16\,970$ & 2, 3, 5, 7 \\
$18$ & (B) & $627$ & $11\,925$, $18\,097$ & 2, 3, 5, 7, 11, 13, 19, 73 \\
$19$ & (B) & $690$ & $16\,515$, $23\,615$ & 2, 3, 5, 7 \\
$20$ & (B) & $756$ & $16\,726$, $23\,280$ & 2, 3, 5, 7, 11 \\
$21$ & (B) & $825$ & $19\,395$, $29\,419$ & 2, 3, 5, 7, 11, 13, 43 \\
$22$ & (B) & $897$ & $24\,232$, $32\,313$ & 2, 3, 5, 7, 23 \\
$23$ & (B) & $972$ & $27\,576$, $37\,969$ & 2, 3, 5, 7, 11, 13, 17 \\
$24$ & (B) & $1050$ & $26\,445$, $38\,513$ & 2, 3, 5, 7, 13, 17 \\
$25$ & (B) & $1131$ & $33\,834$, $48\,397$ & 2, 3, 5, 7, 11, 13, 17, 29, 61 \\
$26$ & (B) & $1215$ & $37\,129$, $52\,010$ & 2, 3, 5, 7, 11 \\
$27$ & (B) & $1302$ & $36\,029$, $58\,139$ & 2, 3, 5, 7, 11, 13, 19 \\
$28$ & (B) & $1392$ & $43\,386$, $61\,246$ & 2, 3, 5, 7, 17, 29, 547 \\
$29$ & (B) & $1485$ & $50\,356$, $73\,290$ & 2, 3, 5, 7, 11, 43 \\
$30$ & (B) & $1581$ & $49\,603$, $76\,154$ & 2, 3, 5, 7, 11, 13, 19, 31 \\
$31$ & (B) & $1680$ & $60\,365$, $88\,851$ & 2, 3, 5, 7, 11, 13, 19 \\
$32$ & (C) & $294$ & $23\,248$, $26\,316$ & 2, 3, 5, 7, 11, 13, 17, 19, 23, 29, 31 \\
$33$ & (C) & $303$ & $23\,632$, $31\,232$ & 2, 3, 5, 7, 11, 13, 17, 19, 23, 29, 31, 67 \\
$34$ & (C) & $312$ & $26\,593$, $30\,869$ & 2, 3, 5, 7, 11, 13, 17, 19, 23, 29, 31 \\
$35$ & (C) & $321$ & $27\,783$, $34\,622$ & 2, 3, 5, 7, 11, 13, 17, 19, 23, 29, 31 \\
\bottomrule
\end{tabular}
\end{table}

Together with \cref{app:PE1:corrections}, the theorem gives the finite range of part (v) of \cref{src:15.5}.

\begin{corollary}\label{app:PE1:cor3}
Let $5\le e\le36$ and $g=C_e-e-3$.
Every structural law of type $(1,e,D_e,g)$ with onto quadratic product, over every nonzero commutative ring, has optimal multiplication rate, with arbitrary top corrections and arbitrary rank of the cubic map.
Over an algebraically closed field of any characteristic, every local algebra with radical Hilbert function $(1,e,D_e,g)$ is smoothable.
\end{corollary}

\begin{proof}
By \cref{app:PE1:start} the criterion holds for these pairs $(e,g)$ in every characteristic.
Parts (i) and (iii) of \cref{app:PE1:corrections} give the two assertions.
\end{proof}

On the second extra cubic row the proof in \cref{sec:app:PE2} covers all embedding dimensions, and it uses the present theorem for the cases $e\le31$ as starting cases.
The steps from $s=31$ to $s=59$ in \cref{tab:PE1:steps2} are therefore not needed for the final result, and they give an independent proof for these embedding dimensions.
On the third row the theorem is used in two ways.
It gives the finite range of embedding dimensions in which the result holds over an arbitrary base ring, and it supplies the starting cases of the induction in the other parts of this appendix.
The cases $e=3$ and $e=4$ of the theorem lie outside the range $e\ge5$ of \cref{src:15.5} and serve only as possible starting cases.

\subsubsection{The certificate files}\label{sec:app:PE1:files}

The certificates of \cref{tab:PE1:direct,tab:PE1:steps2,tab:PE1:steps3} are too large to print.
The next two remarks say where they are and what they contain.
All file names are relative to the directory of the source package that holds the unpacked certificate archives.

\begin{remark}\label{app:PE1:rem2}
The direct certificates are the following files.
For $(e,g)$ equal to $(3,4)$, $(3,5)$, $(4,13)$, $(4,14)$, $(5,27)$, $(5,28)$, $(6,47)$ or $(6,48)$ the file is
\begin{center}
\texttt{29\_round45\_47\_point\_kernel\_sources/}\\
\texttt{continuation\_round45\_cert\_$e$\_$g$.json}.
\end{center}
For $e\ge7$ the file is \texttt{continuation\_round49\_cert\_$e$\_$g$.json}, or the same name with the ending \texttt{\_sparse.json} or \texttt{\_perturbed.json}, in the directory
\begin{itemize}
\item \texttt{29\_round49\_uniform\_grid\_sources} for $(7,74)$ and $(7,75)$;
\item \texttt{29\_round50\_sparse\_gap\_sources} for $(8,110)$ and $(9,154)$;
\item \texttt{29\_round52\_53\_pair\_lift\_sources} for $(9,153)$ and $(10,208)$;
\item \texttt{29\_round59\_embedding12\_sources} for $(11,272)$, $(12,349)$, $(12,350)$, $(13,440)$;
\item \texttt{29\_round60\_embedding13\_sources} for $(13,439)$ and $(14,544)$;
\item \texttt{29\_round61\_sources} for $(15,663)$ and $(16,798)$;
\item \texttt{29\_round63\_sources} for $(14,543)$, $(15,662)$, $(17,950)$, $(18,1120)$;
\item \texttt{29\_round64\_sources} for $(16,797)$.
\end{itemize}
Each file first contains the integers $e$ and $g$, the rank $gl$ to be reached, and the selected cubics.
The selected cubics are given by their positions in the list of all monomials of degree at most three in $x_1,\dots,x_e$, which is ordered by degree and, within one degree, lexicographically by the multisets of indices of the variables.
Then come the two integer witnesses.
Each consists of the $n$ points, as lists of $e$ integers, and of the selected columns; a column of $J$ is the pair $(a,i)$ of a point and a coordinate, numbered $ae+i$ from zero.
In the compressed form a witness also contains, for each of the last $g$ points, the set $r_h$ of \cref{app:PE1:lem8}, as positions in the list of the omitted cubics.
It contains the integers that make up its excluded integer: the denominator $d$, in the compressed form also the $g$ local denominators, the divisors removed from the selected matrix, its reduced determinant, and the excluded integer itself.
Next come the greatest common divisor $\mathfrak g$ of the two excluded integers and its factorization into primes.
Last, for each prime $p$ dividing $\mathfrak g$, there is a finite-field witness: the coefficients of an irreducible polynomial $f$ over $\F_p$, from the constant term up, or nothing when the field is $\F_p$; the $n$ points; and $gl$ selected columns of $J$.
An element $\sum_ic_i\omega^i$ of $\F_p[\omega]/(f)$ is written as the integer $\sum_ic_ip^i$ with $0\le c_i<p$.
The polynomials $f$ have degree $4$, $3$, $2$ for $p=2,3,5$, and the other finite-field witnesses are over $\F_p$.

The written proofs in the source package state how these files were checked.
The determinants were computed with exact integer arithmetic, the factorizations of $\mathfrak g$ were checked by multiplication and by tests of primality, and the ranks over the finite fields were computed by Gaussian elimination in exact arithmetic.
A field $\F_p[\omega]/(f)$ is used only after every nonzero element has been inverted in it, which shows that $f$ is irreducible.
For most of the files the rank of the uncompressed evaluation map $\varepsilon_{X,P}$ was also recomputed at all configurations of the certificate, by a separate program that differentiates the relations directly.
These computations prove the criterion for the listed pairs $(e,g)$ and for no others.
They do not show that the criterion holds at a general configuration of points, and they say nothing about the configurations that were not tested.
\end{remark}

\begin{remark}\label{app:PE1:rem3}
The step certificates are the following files.
\begin{itemize}
\item Kind (1), for $k=2$: \texttt{continuation\_round63\_layer\_$s$\_cert.json}, for $16\le s\le24$ and $s=27,28$ in \texttt{29\_round63\_sources}, for $25\le s\le34$ in \texttt{29\_round64\_sources}, and for $30\le s\le36$ and $s=39,40$ in \texttt{29\_round65\_sources}.
Where a file occurs in two directories, the two copies are identical.
\item Kind (2), for $k=2$: \texttt{continuation\_round65\_schur\_2\_$s$\_cert.json}, for $s=37,38,41,42$ in \texttt{29\_round65\_sources}, for $43\le s\le51$ in \texttt{29\_round66\_sources}, for $52\le s\le56$ in \texttt{29\_round67\_sources}, and for $57\le s\le59$ in \texttt{29\_round68\_sources}.
\item Kind (3), for $k=3$: \texttt{continuation\_round64\_transport\_$s$\_cert.json}, for $16\le s\le22$ in \texttt{29\_round64\_sources}, for $23\le s\le27$ in \texttt{29\_round65\_sources}, for $s=28,29$ in \texttt{29\_round66\_sources}, for $s=30$ in \texttt{29\_round67\_sources}, and for $s=31$ in \texttt{29\_round68\_sources}.
\item Kind (4), for $k=3$: \texttt{continuation\_round69\_squarefree\_$s$\_cert.json}, for $s=32$ in \texttt{29\_round69\_sources} and for $33\le s\le35$ in \texttt{29\_round70\_sources}.
\end{itemize}
Each file contains $s$, for the kind (2) also $k$, and the number of rows to be reached.
Each integer witness contains the parameters $a$ and $b$, the list of the vectors $u_i$, in the kind (4) the pairs $(1,w_i)$, and the selected columns.
It also contains the integers that make up its excluded integer: the product of the integers in \eqref{eq:PE1:nonzero} and, where they apply, of $2-a$, $1+t$ and $1+t-s$; for the kinds (2) and (4) the product of the numerators and denominators of the determinants of the matrices $\Pi_{ij}$; the product of the row denominators; the product of the removed divisors; the reduced determinant; and the excluded integer.
Next come $\mathfrak g$, its factorization, and a finite-field witness for every prime dividing $\mathfrak g$, with the field, the parameters and the selected columns.
In the files of the kind (4) each finite-field witness says whether it uses the choice (C) and the matrix $Z$, or the choice (B) and the matrix $\mathcal R$.
Field elements are encoded as in \cref{app:PE1:rem2}, and the degrees of the fields are between $1$ and $14$.

The columns are numbered as follows.
In the kinds (1) and (3) the columns (b) of $i$ come first, $s+2$ of them for each $i$ in the order $\mu=1,x_1,\dots,x_s,y$, then the columns (c), then for each $c'\le k$ the columns (a), and for $k=3$ the columns (d), with the monomials $q$ ordered as the selected cubics in \cref{app:PE1:rem2}.
In the kinds (2) and (4) the columns of $Z$ are, in this order, the columns (b) of $i$ with $\mu=1,x_i,y$ for $i=1,\dots,s$, the columns (c), the columns (a), and for $k=3$ the columns (d) of the monomials $1$, then $x_1,\dots,x_s$, then $x_1^2,\dots,x_s^2$.
The rows belong to the new points in the order $(0,1)$, then $(e_i,1)$ and $(a\,e_i,1)$ for $i=1,\dots,s$, then in the kinds (1) and (3) the pair points, then the special point of the second layer and the points $e_i+t\,e_{i+1}$; each point has $k$ rows.

The written proofs in the source package state that the exact determinants, the factorizations of $\mathfrak g$ and the ranks over the finite fields were computed as for the direct certificates.
For the kind (1) with $16\le s\le29$ and for the kind (3) with $16\le s\le26$ the rank was also recomputed at all parameters of the certificate by a separate program.
That program interpolates the polynomials $C(f)$ and $B(f)$ by solving the evaluation systems and differentiates the equations directly, without the formulas of \cref{app:PE1:lem6,app:PE1:lem7}.
These certificates prove the hypothesis of \cref{app:PE1:induction} for the listed values of $s$ and for no others.
They do not prove that the matrices have full row rank for a general choice of the parameters.
\end{remark}

Three direct certificates that enter \cref{app:PE1:start} are not in the source package.

\begin{remark}\label{app:PE1:gap1}
The statements $\mathcal P_{8,3}$, $\mathcal P_{10,3}$ and $\mathcal P_{11,2}$ are used in \cref{app:PE1:start}, for the entries marked $\dagger$ in \cref{tab:PE1:direct}.
The written proofs in the source package describe a direct certificate in compressed form for each of them.
For $(e,g)=(8,109)$ it uses two configurations obtained by small changes of a sparse configuration, and its compressed matrices have $327$ rows.
For $(10,207)$ it uses two configurations of the same kind, with $621$ rows.
For $(11,273)$ it uses two sparse configurations, with $546$ rows.
They give the lengths of the two determinants and the primes with a finite-field witness, as listed in \cref{tab:PE1:direct}.
They state that the determinants and all finite-field witnesses were computed exactly, and that the factorizations were checked by multiplication and tests of primality.
For $(10,207)$ and $(11,273)$ they also state that the rank of the uncompressed evaluation map was recomputed at $11$ and at $7$ configurations, respectively.
The file of the first certificate is named there \texttt{continuation\_round49\_cert\_8\_109\_perturbed.json}; the names of the other two files are not given.

What is missing is the certificates themselves.
None of the three files is in the certificate archives of the source package, and the two written proofs that describe them have no archive of their own.
So these three cases cannot be checked from the source package.
They are used for $e=8$ and $e=10$ on the third extra cubic row, and for $e=11$ on the second row.
They are not used to start the chains of step certificates, which start at $s=16$.
\end{remark}

\subsection{The second extra cubic row in every characteristic}\label{sec:app:PE2}

This subsection proves the statement $\mathcal P_{e,2}$ of \cref{loc:S08:upper} for every embedding dimension $e\ge3$ and in every characteristic.
By the criterion of \cref{loc:S08:upper} this gives the positive theorem for the second extra cubic row $g=C_e-e-2$ over an arbitrary commutative base ring.
The result is \cref{app:PE2:row2}, at the end of the subsection.

The proof is by induction on the embedding dimension.
The induction step of \cref{sec:app:PE1} passes from $s$ coordinates to $s+1$ coordinates if a certain linear map, which involves the two layers of new points alone, is onto.
We call this condition the two-layer test.
For each $s$ it is a statement about the rank of one matrix, whose size grows like $s^2$.
The starting cases of the induction are finite computations, and we take them from \cref{sec:app:PE1}.
What has to be proved here is the two-layer test for all $s$ at once.

The proof has four parts.
Firstly, we choose the two layers and the cubics in an explicit family that depends on two scalars $a$, $b$ and on $s$ vectors $u_i$ of $k^2$.
For this family most of the matrix can be eliminated by hand, and a matrix with $2(3s+2)$ rows and $2(3s+3)$ columns remains.
Secondly, when the $u_i$ are built from the powers of a root of unity $z$ of order $s$, the reduced matrix commutes with a cyclic shift.
It then splits into blocks, one for each character $\lambda$ of the cyclic group of order $s$.
There are $s-2$ blocks of size $6\times6$ and two blocks of sizes $8\times10$ and $8\times8$, and their entries are explicit rational functions of $z$, $\lambda$ and $s$.
Thirdly, the blocks are shown to have full rank.
In characteristic zero this is done for $s\ge31$ by an estimate on the unit circle.
In a characteristic $p$ that does not divide $s$ it is done by exact computations with finitely many values of $(a,b)$: with integer matrices when $p$ lies outside an explicit set $\mathcal E$ of $22$ primes, and with matrices over the prime field or over a finite extension of it for each prime of $\mathcal E$.
Fourthly, when $p$ divides $s$ there is no root of unity of order $s$.
In that case $s/p$ cycles of length $p$ and a unipotent matrix take the place of the single cycle and the diagonal matrix.
The group algebra of the cyclic group of order $p$ is a local ring, and Nakayama's lemma reduces the two-layer test to the invertibility of one explicit matrix of size $6\times6$ when $p$ is odd, and of three such matrices when $p=2$.

Throughout this subsection $k$ is an algebraically closed field of characteristic $p\ge0$, and $s\ge3$ is the number of old coordinates.
Only the second extra cubic row occurs, so the letter $k$ is never the number of a row.
The letters $a$, $t$, $u$, $v$, $z$ and the Greek letters introduced below are local to this subsection.
In particular $t$ is a scalar here, and it is not the variable of the evaluation algebra of \cref{loc:S08:upper}.
We write $\mathbf e_i$ for the standard basis vectors of $k^s$, and $\mathbf f_0=(1,0)^\top$, $\mathbf f_1=(0,1)^\top$ for those of $k^2$.
An integer that occurs in a formula over $k$ stands for its image in $k$.

\subsubsection{The two-layer test}\label{sec:app:PE2:test}

We recall the data of the induction step from \cref{loc:S08:upper}.
Fix a scalar $b\in k$ different from $0$ and $1$, a set $X_1\subset k^s$ that is unisolvent for quadratics, a set $X_b\subset k^s$ that is unisolvent for affine functions, and homogeneous cubics $H_1,\dots,H_{s+2}$ in the old coordinates $x_1,\dots,x_s$.
Put
\[
C_j=-I_{X_1,2}H_j,\qquad B_j=-I_{X_b,1}(H_j+bC_j)/(b(b-1)),
\]
and
\[
Q_j=H_j+yC_j+(y^2-y)B_j\quad(1\le j\le s+2),\qquad Q_y=y(y-1)(y-b).
\]
The new points are the points $(\xi,1)$ with $\xi\in X_1$ and the points $(\xi,b)$ with $\xi\in X_b$.
There are $(s^2+5s+4)/2$ of them, and each of the $s+3$ polynomials $Q_1,\dots,Q_{s+2},Q_y$ vanishes at each new point.
We write a new point as $P=(\xi,\eta)$, where $\xi=(\xi_i)$ is its position in $k^s$ and $\eta\in\{1,b\}$ is its layer.

\begin{definition}\label{app:PE2:def1}
The isolated differential of the data $b$, $X_1$, $X_b$, $H_1,\dots,H_{s+2}$ is the following linear map.
An element of its source consists of a variation $(\delta\xi,\delta\eta)\in k^{s+1}$ of each new point and of a variation of the coefficients of the $s+2$ monomials
\[
y,\ yx_1,\ \dots,\ yx_s,\ y^2
\]
in each of the $s+3$ polynomials.
Its target has one coordinate for each pair $(Q,P)$ of a polynomial and a new point.
The coordinate of the image at $(Q,P)$ is the resulting variation of the value $Q(P)$, namely
\[
\sum_{i=1}^{s}\frac{\partial Q}{\partial x_i}(P)\,\delta\xi_i+\frac{\partial Q}{\partial y}(P)\,\delta\eta+(\delta Q)(P),
\]
where $(\delta\xi,\delta\eta)$ is the variation of $P$ and $\delta Q$ is the combination of the listed monomials with the varied coefficients of $Q$.
We say that the two-layer test holds for $s$ over $k$ if the isolated differential is onto for some choice of the data.
\end{definition}

The listed monomials are the lower monomials of the new evaluation basis that involve $y$.
The isolated differential uses neither the old points nor the old relations.

\begin{proposition}\label{app:PE2:prop1}
Let $s\ge3$.
If $\mathcal P_{s,2}$ holds over $k$ and the two-layer test holds for $s$ over $k$, then $\mathcal P_{s+1,2}$ holds over $k$.
\end{proposition}

This is the induction step of \cref{loc:S08:upper} for the second extra cubic row, and it is proved in \cref{sec:app:PE1}.
The system at the new points that is considered there contains, besides the columns of \cref{app:PE2:def1}, the transported columns that come from the old variations of $Q_y$.
For the second row they are not needed: if the columns of \cref{app:PE2:def1} span the target, then so does the larger set of columns.
In the test the cubics $H_j$ are arbitrary.
They need not be the leading cubics of the relations of a set of old points; this freedom is part of the induction step, and we use it to choose convenient cubics.

\subsubsection{The family of configurations}\label{sec:app:PE2:family}

We now choose the data of the test.
Index the old coordinates by a set $I$ with $s$ elements, and fix a permutation $i\mapsto i^+$ of $I$ without fixed points, which we call the successor.
Fix scalars $a,b\in k$ and put
\[
t=b(1+a)-1 .
\]
Fix vectors $u_i\in k^2$ for $i\in I$, which we call the directions.
We assume the following conditions:
\begin{equation}\label{eq:PE2:cond}
\begin{gathered}
a,\ a-1,\ a-2,\ b,\ b-1,\ t,\ t-1\ \text{ are nonzero};\\
1-(-t)^m\ne0\ \text{ for the length $m$ of each cycle of the successor};\\
u_i\ \text{and}\ u_j\ \text{are linearly independent for}\ i\ne j .
\end{gathered}
\end{equation}
The first layer lies over the set
\[
X_1=\{0\}\cup\{\mathbf e_i,\ a\mathbf e_i: i\in I\}\cup\{\mathbf e_i+\mathbf e_j: i,j\in I,\ i\ne j\},
\]
which has $1+2s+s(s-1)/2=1+s+D_s$ points.
The second layer lies over the set
\[
X_b=\{0\}\cup\{\mathbf e_i+t\,\mathbf e_{i^+}: i\in I\},
\]
which has $s+1$ points.
The cubics are the $s$ coordinate cubics $x_i^3$, $i\in I$, and two more cubics, which we write as one cubic with values in $k^2$:
\[
H=\sum_{i\in I}u_i\,x_i^2(\bar x-x_i),\qquad \bar x=\sum_{j\in I}x_j .
\]
Accordingly we index the first $s$ polynomials of the test by $I$, so that $Q_i$ belongs to $x_i^3$, and we write $Q_H=(Q_{s+1},Q_{s+2})^\top$ for the pair of polynomials that belongs to $H$.

Each choice has a purpose.
The polynomial $Q_i$ will depend on $x_i$ and $y$ only, so that the derivatives of the $Q_i$ with respect to the old coordinates form a diagonal matrix and the variations of the points can be eliminated.
The points $\mathbf e_i+\mathbf e_j$ of the first layer will be used to eliminate most of the remaining unknowns, and the linear independence of the directions is what makes this possible.
The scalars $a$ and $b$ and the directions remain free; later they are specialized.

\begin{lemma}\label{app:PE2:lem1}
Assume \eqref{eq:PE2:cond}.
\begin{enumerate}[label=(\roman*)]
\item The set $X_1$ is unisolvent for quadratics, and the set $X_b$ is unisolvent for affine functions.
\item For the cubic $x_i^3$ the interpolants are $C_i=-(1+a)x_i^2+ax_i$ and $B_i=x_i/b$, so that
\[
Q_i=x_i^3+y\bigl(-(1+a)x_i^2+ax_i\bigr)+(y^2-y)\,x_i/b .
\]
Moreover $Q_i(x,1)=x_i(x_i-1)(x_i-a)$ and $Q_i(x,b)=x_i(x_i-1)(x_i-t)$.
\item There are unique vectors $v_i\in k^2$, $i\in I$, such that
\begin{equation}\label{eq:PE2:slopes}
v_i+t\,v_{i^+}=-\frac{t\bigl((1-b)u_i+(t-b)u_{i^+}\bigr)}{b(b-1)}\qquad\text{for all }i\in I,
\end{equation}
and for the cubic $H$ the interpolants are
\[
C_H=-\sum_{i\in I}u_i\,x_i(\bar x-x_i),\qquad B_H=\sum_{i\in I}v_i\,x_i ,
\]
so that $Q_H=H+yC_H+(y^2-y)B_H$.
\end{enumerate}
\end{lemma}

We call the vectors $v_i$ the slopes.

\begin{proof}
(i) The number of points of $X_1$ equals the number of monomials of degree at most two, so it suffices to show that a polynomial $f$ of degree at most two that vanishes on $X_1$ is zero.
The restriction of $f$ to the $i$th coordinate axis is a polynomial of degree at most two in one variable that vanishes at $0$, $1$ and $a$.
These are three distinct values, so the restriction is zero.
Hence $f$ has no constant term and no terms $x_i$ or $x_i^2$, that is, $f=\sum_{i<j}f_{ij}x_ix_j$ for some order on $I$.
Then $f(\mathbf e_i+\mathbf e_j)=f_{ij}$, and so $f=0$.

Let $f=f_0+\sum_if_ix_i$ be an affine function that vanishes on $X_b$.
Then $f_0=f(0)=0$ and $f_i+tf_{i^+}=0$ for all $i$.
If $i$ lies on a cycle of length $m$ of the successor, then $m$ applications of this relation give $f_i=(-t)^mf_i$, and so $f_i=0$ by \eqref{eq:PE2:cond}.
Since $X_b$ has $s+1$ points, it is unisolvent for affine functions.
The same argument, applied to the two coordinates of the vectors, shows that the linear system \eqref{eq:PE2:slopes} has only the zero solution when its right side is replaced by zero.
It has as many equations as unknowns, so it has a unique solution.

(ii) By the uniqueness of the interpolants it is enough to check three facts: the stated $C_i$ has degree at most two, the stated $B_i$ is affine, and the polynomials $x_i^3+C_i$ and $x_i^3+bC_i+b(b-1)B_i$ vanish on $X_1$ and on $X_b$ respectively.
We have
\[
x_i^3+C_i=x_i(x_i-1)(x_i-a)
\]
and
\[
x_i^3+bC_i+b(b-1)B_i=x_i^3-b(1+a)x_i^2+(ab+b-1)x_i=x_i(x_i-1)(x_i-t),
\]
because $b(1+a)=1+t$ and $ab+b-1=t$.
Every coordinate of a point of $X_1$ is $0$, $1$ or $a$, and every coordinate of a point of $X_b$ is $0$, $1$ or $t$.
The two displayed polynomials are $Q_i(x,1)$ and $Q_i(x,b)$.

(iii) The polynomial $C_H$ has degree two and $B_H$ is linear.
We have
\[
H+C_H=\sum_{i\in I}u_i\,x_i(x_i-1)(\bar x-x_i).
\]
At $0$ every term vanishes.
At $\mathbf e_i$ and at $\mathbf e_i+\mathbf e_j$ every coordinate is $0$ or $1$, so every term vanishes.
At $a\mathbf e_i$ the only nonzero coordinate is $x_i$, and $\bar x-x_i=0$.
Hence $H+C_H$ vanishes on $X_1$.
Next, $H+bC_H+b(b-1)B_H$ vanishes at $0$.
At the point $\mathbf e_i+t\mathbf e_{i^+}$ we have $x_i=1$, $x_{i^+}=t$ and $\bar x=1+t$, so that
\[
H=t\,u_i+t^2u_{i^+},\qquad C_H=-t\,(u_i+u_{i^+}),\qquad B_H=v_i+t\,v_{i^+} .
\]
Therefore
\[
H+bC_H+b(b-1)B_H=t(1-b)u_i+t(t-b)u_{i^+}+b(b-1)(v_i+t\,v_{i^+}),
\]
which is zero by \eqref{eq:PE2:slopes}.
\end{proof}

Next we eliminate the variations of the points.
Let $P=(\xi,\eta)$ be a new point, and put $\bar\xi=\sum_{i\in I}\xi_i$.
By \cref{app:PE2:lem1}(ii) the polynomial $Q_i$ involves only $x_i$ and $y$.
Its derivatives at $P$ are
\[
d_i(P)=\frac{\partial Q_i}{\partial x_i}(P)=3\xi_i^2-2\eta(1+a)\xi_i+\delta_\eta,\qquad
g_i(P)=\frac{\partial Q_i}{\partial y}(P)=-(1+a)\xi_i^2+a\xi_i+\frac{(2\eta-1)\xi_i}{b},
\]
where
\[
\delta_\eta=\eta a+\frac{\eta(\eta-1)}{b},\qquad\text{so that}\quad\delta_1=a,\quad\delta_b=t .
\]
On the first layer $\xi_i$ is a root of $x(x-1)(x-a)$, and $d_i(P)$ is the derivative of this polynomial at that root: it equals $a$, $1-a$ or $a(a-1)$ according as $\xi_i$ is $0$, $1$ or $a$.
On the second layer it equals $t$, $1-t$ or $t(t-1)$ according as $\xi_i$ is $0$, $1$ or $t$.
In all cases $d_i(P)\ne0$ by \eqref{eq:PE2:cond}.
The derivative of $Q_y$ with respect to $y$ at $y=\eta$ is
\[
Q_y'(1)=1-b,\qquad Q_y'(b)=b(b-1),
\]
and it is nonzero as well.

Differentiating $H$, $C_H$ and $B_H$ we find
\begin{align*}
\frac{\partial Q_H}{\partial x_i}&=u_i(2x_i-y)(\bar x-x_i)+\sum_{m\in I}u_m(x_m^2-yx_m)-u_i(x_i^2-yx_i)+(y^2-y)\,v_i,\\
\frac{\partial Q_H}{\partial y}&=C_H+(2y-1)B_H=\sum_{m\in I}\bigl(-u_m\,x_m(\bar x-x_m)+(2y-1)\,v_m\,x_m\bigr).
\end{align*}
For the first formula we used that the derivative of $x_m^2(\bar x-x_m)$ with respect to $x_i$ is $x_m^2$ for $m\ne i$ and $2x_i(\bar x-x_i)$ for $m=i$, and similarly for $x_m(\bar x-x_m)$.
We put
\[
w_P=\sum_{m\in I}u_m(\xi_m^2-\eta\xi_m)
\]
and define the ratios
\begin{align}
R_i(P)&=\frac{1}{d_i(P)}\frac{\partial Q_H}{\partial x_i}(P)
=\frac{u_i(2\xi_i-\eta)(\bar\xi-\xi_i)+w_P-u_i(\xi_i^2-\eta\xi_i)+\eta(\eta-1)\,v_i}{d_i(P)},\label{eq:PE2:Ri}\\
R_y(P)&=\frac{1}{Q_y'(\eta)}\Bigl(\sum_{m\in I}\bigl(-u_m\,\xi_m(\bar\xi-\xi_m)+(2\eta-1)\,v_m\,\xi_m\bigr)-\sum_{m\in I}R_m(P)\,g_m(P)\Bigr).\label{eq:PE2:Ry}
\end{align}
They are vectors of $k^2$.
In both sums of \eqref{eq:PE2:Ry} only the indices $m$ with $\xi_m\ne0$ contribute, because $g_m(P)=0$ when $\xi_m=0$.

\begin{lemma}\label{app:PE2:lem2}
Assume \eqref{eq:PE2:cond}.
Let $\Psi$ be the linear map that sends a tuple $\bigl((q_i)_{i\in I},q_y,q_H\bigr)$, in which the $q_i$ and $q_y$ are affine functions of $(x,y)$ and $q_H$ is a pair of affine functions of $(x,y)$, to the family of vectors
\begin{equation}\label{eq:PE2:residual}
q_H(P)+\sum_{i\in I}R_i(P)\,q_i(P)+R_y(P)\,q_y(P)\in k^2,
\end{equation}
one for each new point $P$.
The isolated differential of the family is onto if and only if $\Psi$ is onto.
The source of $\Psi$ has dimension $(s+3)(s+2)=s^2+5s+6$, and its target has dimension $s^2+5s+4$.
\end{lemma}

\begin{proof}
A variation of the coefficients of $y,yx_1,\dots,yx_s,y^2$ in a polynomial $Q$ is $\delta Q=y\,q$ with an affine function $q$ of $(x,y)$, and every affine function occurs once.
Its value at $P=(\xi,\eta)$ is $\eta\,q(P)$.
Write $q_i$, $q_y$, $q_H$ for the affine functions that belong to $Q_i$, $Q_y$, $Q_H$.
Since $Q_i$ involves only $x_i$ and $y$, and $Q_y$ involves only $y$, the coordinates of the isolated differential at the point $P$ are
\begin{align*}
&d_i(P)\,\delta\xi_i+g_i(P)\,\delta\eta+\eta\,q_i(P)&&\text{for }Q_i,\\
&Q_y'(\eta)\,\delta\eta+\eta\,q_y(P)&&\text{for }Q_y,\\
&\sum_{i\in I}\frac{\partial Q_H}{\partial x_i}(P)\,\delta\xi_i+\frac{\partial Q_H}{\partial y}(P)\,\delta\eta+\eta\,q_H(P)&&\text{for }Q_H .
\end{align*}
The variation $(\delta\xi,\delta\eta)$ of $P$ occurs in the coordinates at $P$ and in no others.
Let target values $r_i$, $r_y\in k$ and $r_H\in k^2$ be given at $P$.
Since $d_i(P)$ and $Q_y'(\eta)$ are nonzero, the first two lines take the values $r_i$ and $r_y$ if and only if
\[
\delta\eta=\frac{r_y-\eta\,q_y(P)}{Q_y'(\eta)},\qquad
\delta\xi_i=\frac{r_i-g_i(P)\,\delta\eta-\eta\,q_i(P)}{d_i(P)} .
\]
With these values the third line equals
\[
\sum_{i\in I}R_i(P)\bigl(r_i-\eta\,q_i(P)\bigr)+R_y(P)\bigl(r_y-\eta\,q_y(P)\bigr)+\eta\,q_H(P),
\]
because the total coefficient of $\delta\eta$ is $\partial Q_H/\partial y-\sum_iR_ig_i=Q_y'(\eta)R_y(P)$.
So the third line takes the value $r_H$ if and only if
\[
\eta\Bigl(q_H(P)-\sum_{i\in I}R_i(P)\,q_i(P)-R_y(P)\,q_y(P)\Bigr)=r_H-\sum_{i\in I}R_i(P)\,r_i-R_y(P)\,r_y .
\]
When the target values range over all possibilities, the right side ranges over all of $k^2$, independently at each new point.
Since $\eta\ne0$, the isolated differential is onto if and only if the vectors $q_H(P)-\sum_iR_i(P)q_i(P)-R_y(P)q_y(P)$ can be prescribed at all new points at once.
Replacing $q_i$ and $q_y$ by their negatives gives the map $\Psi$.
The space of affine functions of $(x,y)$ has dimension $s+2$, and there are $s+3$ of them in a tuple.
The number of new points is $(s^2+5s+4)/2$.
\end{proof}

The gain of this step is that $\Psi$ has only two more columns than rows, although both numbers still grow like $s^2$.

\subsubsection{Elimination of the pair points}\label{sec:app:PE2:pairs}

Most of the new points are the points $(\mathbf e_i+\mathbf e_j,1)$ of the first layer, which we call the pair points.
There are $s(s-1)/2$ of them, against $3s+2$ other new points.
At a pair point the ratios $R_m$ are simple multiples of the directions, and this allows us to remove all pair points together with as many coefficients of the source.
What remains is a map from a space of dimension $6s+6$ to a space of dimension $6s+4$.
This is the case of two extra cubics of the elimination described in \cref{sec:app:PE1}; we restate it in the notation of this subsection, because the later parts use its explicit formulas.

We write the affine functions of a tuple in the source of $\Psi$ as
\[
q_i=\alpha_i+\sum_{j\in I}\theta_{ij}\,x_j+\gamma_i\,y,\qquad
q_y=\psi^c+\sum_{j\in I}\psi_j\,x_j+\psi^y\,y,\qquad
q_H=\varphi^c+\sum_{j\in I}\varphi_j\,x_j+\varphi^y\,y,
\]
with scalars $\alpha_i,\theta_{ij},\gamma_i,\psi^c,\psi_j,\psi^y\in k$ and vectors $\varphi^c,\varphi_j,\varphi^y\in k^2$, and we put $\theta_i=\theta_{ii}$.
We call a tuple retained if $\theta_{ij}=0$ for all $i\ne j$.
The retained tuples form a subspace of dimension $3s+(s+2)+2(s+2)=6s+6$.
We call the $3s+2$ new points that are not pair points the retained points.
They are
\[
O_1=(0,1),\quad P^1_i=(\mathbf e_i,1),\quad P^a_i=(a\mathbf e_i,1),\quad O_b=(0,b),\quad P^t_i=(\mathbf e_i+t\,\mathbf e_{i^+},b)\qquad(i\in I).
\]
For a new point $P=(\xi,\eta)$ we call $\mathcal A(P)=\{i\in I:\xi_i\ne0\}$ its active set.
A retained point has at most two active indices.

Put
\[
\kappa=\frac1{1-a}+\frac2a=\frac{2-a}{a(1-a)},\qquad
\chi_m=-\frac{u_m}{1-b}-\frac{u_m}{b(1-a)}+\frac{v_m}{1-b}\in k^2\quad(m\in I).
\]
By \eqref{eq:PE2:cond} the scalar $\kappa$ is defined and nonzero.

\begin{lemma}\label{app:PE2:lem3}
Assume \eqref{eq:PE2:cond}, and let $P=(\mathbf e_v+\mathbf e_w,1)$ be a pair point.
Then
\[
R_m(P)=\frac{u_m}{1-a}\ \text{ if }m\in\{v,w\},\qquad R_m(P)=-\frac{2u_m}{a}\ \text{ if }m\notin\{v,w\},\qquad R_y(P)=\chi_v+\chi_w .
\]
\end{lemma}

\begin{proof}
At $P$ we have $\xi_v=\xi_w=1$, all other coordinates are zero, $\bar\xi=2$ and $\eta=1$.
So $w_P=0$ and $\eta(\eta-1)=0$.
For $m\in\{v,w\}$ the numerator in \eqref{eq:PE2:Ri} is $u_m(2-1)(2-1)-u_m(1-1)=u_m$, and $d_m(P)=1-a$.
For $m\notin\{v,w\}$ the numerator is $u_m(0-1)(2-0)=-2u_m$, and $d_m(P)=a$.
In \eqref{eq:PE2:Ry} the first sum is $-u_v-u_w+v_v+v_w$.
For $m\in\{v,w\}$ we have $g_m(P)=-(1+a)+a+1/b=(1-b)/b$, and $g_m(P)=0$ for the other $m$.
With $Q_y'(1)=1-b$ this gives
\[
R_y(P)=\frac{-u_v-u_w+v_v+v_w}{1-b}-\frac{u_v+u_w}{b(1-a)}=\chi_v+\chi_w .\qedhere
\]
\end{proof}

For $i\ne j$ let $\varpi_{ij}$ be the tuple with $q_i=x_j$ and $q_H=(2/a)\,u_i\,x_j$, all other affine functions being zero.
By \eqref{eq:PE2:residual},
\begin{equation}\label{eq:PE2:pivotcol}
\Psi(\varpi_{ij})(P)=\xi_j\Bigl(R_i(P)+\frac{2}{a}\,u_i\Bigr)\qquad\text{for every new point }P=(\xi,\eta).
\end{equation}
At a pair point $(\mathbf e_v+\mathbf e_w,1)$ this vanishes if $j\notin\{v,w\}$, because then $\xi_j=0$.
If $j\in\{v,w\}$ but $i\notin\{v,w\}$, it vanishes by \cref{app:PE2:lem3}.
If $\{i,j\}=\{v,w\}$, it equals $u_i/(1-a)+2u_i/a=\kappa u_i$.
So $\Psi(\varpi_{ij})$ vanishes at every pair point except $(\mathbf e_i+\mathbf e_j,1)$, where its value is $\kappa u_i$.
The tuple $\varpi_{ij}$ is the coordinate vector of $\theta_{ij}$ plus a retained tuple.
Hence the tuples $\varpi_{ij}$, $i\ne j$, together with a basis of the retained tuples, form a basis of the source of $\Psi$.

For a retained tuple $q$ and $i\ne j$ we write
\begin{equation}\label{eq:PE2:Omega}
\begin{aligned}
\Omega_{ij}(q)={}&u_i\Bigl(\kappa(\alpha_i+\gamma_i)+\frac{\theta_i}{1-a}\Bigr)+u_j\Bigl(\kappa(\alpha_j+\gamma_j)+\frac{\theta_j}{1-a}\Bigr)+\varphi_i+\varphi_j\\
&+(\chi_i+\chi_j)(\psi_i+\psi_j+\psi^c+\psi^y)+\varphi^c+\varphi^y-\frac2a\sum_{m\in I}u_m(\alpha_m+\gamma_m).
\end{aligned}
\end{equation}

\begin{proposition}\label{app:PE2:prop2}
Assume \eqref{eq:PE2:cond}.
\begin{enumerate}[label=(\roman*)]
\item For every retained tuple $q$ and every pair $i\ne j$ we have $\Psi(q)(\mathbf e_i+\mathbf e_j,1)=\Omega_{ij}(q)$.
There are unique scalars $\pi_{ij}(q)$, $i\ne j$, such that
\begin{equation}\label{eq:PE2:pairsolve}
\Omega_{ij}(q)=\kappa\bigl(\pi_{ij}(q)\,u_i+\pi_{ji}(q)\,u_j\bigr)\qquad\text{for all }i\ne j,
\end{equation}
and they depend linearly on $q$.
The tuple $\hat q=q-\sum_{i\ne j}\pi_{ij}(q)\,\varpi_{ij}$ is the unique tuple of the form $q-\varpi$, with $\varpi$ in the span of the $\varpi_{ij}$, such that $\Psi(\hat q)$ vanishes at all pair points.
\item Let $\Psi^\circ$ be the linear map that sends a retained tuple $q$ to the family of the vectors $\Psi(\hat q)(P)$, one for each retained point $P$.
Explicitly,
\begin{equation}\label{eq:PE2:reduced}
\Psi^\circ(q)(P)=\Psi(q)(P)-\sum_{j\in\mathcal A(P)}\xi_j\sum_{i\in I\setminus\{j\}}\pi_{ij}(q)\Bigl(R_i(P)+\frac2a\,u_i\Bigr),\qquad P=(\xi,\eta).
\end{equation}
Then $\rank\Psi=s(s-1)+\rank\Psi^\circ$.
In particular $\Psi$ is onto if and only if $\Psi^\circ$ is onto.
The source of $\Psi^\circ$ has dimension $6s+6=2(3s+3)$, and its target has dimension $2(3s+2)$.
\end{enumerate}
\end{proposition}

We call $\Psi^\circ$ the reduced map, and $\pi_{ij}(q)$ the pair coefficients of $q$.

\begin{proof}
(i) Let $P=(\mathbf e_i+\mathbf e_j,1)$.
Then $q_H(P)=\varphi^c+\varphi_i+\varphi_j+\varphi^y$, $q_y(P)=\psi^c+\psi_i+\psi_j+\psi^y$, and $q_m(P)=\alpha_m+\gamma_m+\theta_m\xi_m$, where $\xi_m=1$ for $m\in\{i,j\}$ and $\xi_m=0$ otherwise.
By \cref{app:PE2:lem3},
\begin{align*}
\sum_{m\in I}R_m(P)\,q_m(P)&=\sum_{m\in\{i,j\}}\frac{u_m(\alpha_m+\gamma_m+\theta_m)}{1-a}-\frac2a\sum_{m\notin\{i,j\}}u_m(\alpha_m+\gamma_m)\\
&=\sum_{m\in\{i,j\}}u_m\Bigl(\kappa(\alpha_m+\gamma_m)+\frac{\theta_m}{1-a}\Bigr)-\frac2a\sum_{m\in I}u_m(\alpha_m+\gamma_m),
\end{align*}
and $R_y(P)\,q_y(P)=(\chi_i+\chi_j)(\psi^c+\psi_i+\psi_j+\psi^y)$.
Adding $q_H(P)$ gives $\Omega_{ij}(q)$.
Since $u_i$ and $u_j$ are linearly independent and $\kappa\ne0$, the equation \eqref{eq:PE2:pairsolve} for the unordered pair $\{i,j\}$ has a unique solution $(\pi_{ij},\pi_{ji})$.
By the description of $\Psi(\varpi_{ij})$ above, for $\varpi=\sum_{i\ne j}c_{ij}\varpi_{ij}$ the value of $\Psi(q-\varpi)$ at $(\mathbf e_i+\mathbf e_j,1)$ is $\Omega_{ij}(q)-\kappa(c_{ij}u_i+c_{ji}u_j)$.
It vanishes for all pairs if and only if $c_{ij}=\pi_{ij}(q)$ for all $i\ne j$.

(ii) Formula \eqref{eq:PE2:reduced} follows from \eqref{eq:PE2:pivotcol}, because $\xi_j=0$ for $j\notin\mathcal A(P)$.
Let $W_0$ be the span of the $\varpi_{ij}$, a space of dimension $s(s-1)$.
Every tuple can be written uniquely as $\hat q+\varpi$ with $q$ retained and $\varpi\in W_0$, because $q\mapsto\hat q$ differs from the identity by a linear map into $W_0$, and the retained tuples and $W_0$ together span the source.
Split the target of $\Psi$ into the part $T_{\mathrm{pair}}$ that belongs to the pair points and the part $T_{\mathrm{ret}}$ that belongs to the retained points.
In the decomposition $\hat q+\varpi$ the map $\Psi$ becomes
\[
\hat q+\varpi\longmapsto\bigl(\Psi_{\mathrm{pair}}(\varpi),\ \Psi^\circ(q)+\Psi_{\mathrm{ret}}(\varpi)\bigr),
\]
where $\Psi_{\mathrm{pair}}$ and $\Psi_{\mathrm{ret}}$ are the two components of $\Psi$.
The restriction of $\Psi_{\mathrm{pair}}$ to $W_0$ is the direct sum over the pairs of the maps $(c_{ij},c_{ji})\mapsto\kappa(c_{ij}u_i+c_{ji}u_j)$, and it is bijective.
The map is therefore block triangular with a bijective diagonal block of size $s(s-1)$, and its rank is $s(s-1)+\rank\Psi^\circ$.
The dimensions were counted above.
\end{proof}

The remaining parts of this subsection use the following form of the ratios at a retained point $P=(\xi,\eta)$.
For every $i\in I$ put
\[
\ell_P(i)=\frac{-\eta\,\bar\xi\,u_i+\eta(\eta-1)\,v_i}{\delta_\eta}\in k^2 .
\]
If $i\notin\mathcal A(P)$, then $\xi_i=0$ and $d_i(P)=\delta_\eta$, and \eqref{eq:PE2:Ri} gives $R_i(P)=\ell_P(i)+w_P/\delta_\eta$.
For $i\in\mathcal A(P)$ we put
\[
\Delta_i(P)=R_i(P)-\ell_P(i)-\frac{w_P}{\delta_\eta} .
\]
Then for every $i\in I$
\begin{equation}\label{eq:PE2:split}
R_i(P)+\frac2a\,u_i=\Bigl(\ell_P(i)+\frac2a\,u_i\Bigr)+\frac{w_P}{\delta_\eta}+\begin{cases}\Delta_i(P)&\text{if }i\in\mathcal A(P),\\0&\text{otherwise.}\end{cases}
\end{equation}
We call $\ell_P(i)+w_P/\delta_\eta$ the inactive ratio of $i$ at $P$: it is the value that the formula for an inactive index gives, and $\Delta_i(P)$ is the correction for an active index.
The point of \eqref{eq:PE2:split} is that the inactive ratio depends on $i$ only through $u_i$ and $v_i$, and linearly.

\subsubsection{The cyclic family and its Fourier blocks}\label{sec:app:PE2:fourier}

In this part and the next two we assume that the characteristic $p$ of $k$ does not divide $s$; this includes $p=0$.
Then $k$ contains a primitive $s$th root of unity $z$, and we use it to make the family symmetric under a cyclic shift of the coordinates.
The reduced map then commutes with the shift, and it splits into one small block for each eigenvalue of the shift.
We call the block of an eigenvalue a mode.
The point of the construction is that the size of the blocks does not depend on $s$, while their entries depend on $s$ only through a few sums over the roots of unity, which can be evaluated in closed form.

We take $I=\Z/s\Z$ with the successor $i^+=i+1$, so that the successor has one cycle, of length $s$.
Put
\[
Z=\diag(1,z),\qquad u=(1,1)^\top,\qquad u_i=Z^iu=(1,z^i)^\top\quad(i\in\Z/s\Z).
\]
These directions are pairwise linearly independent, because the powers $z^i$, $i\in\Z/s\Z$, are distinct.
Since $\prod_{h\in\Z/s\Z}(X-z^h)=X^s-1$, we have
\[
1-(-t)^s=\prod_{h\in\Z/s\Z}\bigl(1+t\,z^h\bigr),
\]
as one sees by substituting $X=-1/t$ when $t\ne0$.
So for this family the conditions \eqref{eq:PE2:cond} become
\begin{equation}\label{eq:PE2:condcyc}
a,\ a-1,\ a-2,\ b,\ b-1,\ t,\ t-1\ \text{ are nonzero, and }\ 1+t\,z^h\ne0\ \text{ for all }h\in\Z/s\Z .
\end{equation}
Under these conditions the slopes are $v_i=Z^i\beta$, where $\beta=(\beta_0,\beta_1)^\top$ is given by
\[
\beta_e=-\frac{t\bigl((1-b)+(t-b)z^e\bigr)}{b(b-1)(1+t\,z^e)}\qquad(e=0,1).
\]
Indeed, the $e$th coordinate of $v_i+t\,v_{i+1}$ is $z^{ei}\beta_e(1+tz^e)=-t\,z^{ei}\bigl((1-b)+(t-b)z^e\bigr)/(b(b-1))$, which is the $e$th coordinate of the right side of \eqref{eq:PE2:slopes}.
Consequently $\chi_i=Z^i\chi$ with $\chi=(c_0,c_1)^\top$, where
\[
c_e=-\frac1{1-b}-\frac1{b(1-a)}+\frac{\beta_e}{1-b}\qquad(e=0,1).
\]
In this part a subscript $0$ or $1$ on a vector of $k^2$ that has no index in $I$ denotes a coordinate.

\begin{lemma}\label{app:PE2:lem4}
Assume \eqref{eq:PE2:condcyc}.
Let $\sigma$ act on $k^s$ by $(\sigma\xi)_i=\xi_{i-1}$ and on the new points by $\sigma(\xi,\eta)=(\sigma\xi,\eta)$.
\begin{enumerate}[label=(\roman*)]
\item The map $\sigma$ permutes the pair points, it fixes $O_1$ and $O_b$, and it sends $P^1_i$, $P^a_i$, $P^t_i$ to $P^1_{i+1}$, $P^a_{i+1}$, $P^t_{i+1}$.
\item For every new point $P$ and every $i$ we have $w_{\sigma P}=Z\,w_P$, $R_i(\sigma P)=Z\,R_{i-1}(P)$ and $R_y(\sigma P)=Z\,R_y(P)$.
For a retained point also $\ell_{\sigma P}(i)=Z\,\ell_P(i-1)$, and $\Delta_i(\sigma P)=Z\,\Delta_{i-1}(P)$ when $i-1\in\mathcal A(P)$.
\item Let $\sigma$ act on retained tuples by
\[
\alpha_i\mapsto\alpha_{i-1},\quad\theta_i\mapsto\theta_{i-1},\quad\gamma_i\mapsto\gamma_{i-1},\quad\psi_i\mapsto\psi_{i-1},\quad\varphi_i\mapsto Z\varphi_{i-1},
\]
by $\varphi^c\mapsto Z\varphi^c$ and $\varphi^y\mapsto Z\varphi^y$, and trivially on $\psi^c,\psi^y$.
Let it act on families $\Upsilon=(\Upsilon(P))_P$ of vectors indexed by the retained points by $(\sigma\Upsilon)(\sigma P)=Z\,\Upsilon(P)$.
Then $\pi_{i+1,j+1}(\sigma q)=\pi_{ij}(q)$ for all $i\ne j$, and $\Psi^\circ(\sigma q)=\sigma\,\Psi^\circ(q)$.
\end{enumerate}
\end{lemma}

\begin{proof}
(i) The map $\sigma$ sends $\mathbf e_i$ to $\mathbf e_{i+1}$, hence $\mathbf e_i+\mathbf e_j$ to $\mathbf e_{i+1}+\mathbf e_{j+1}$ and $\mathbf e_i+t\mathbf e_{i+1}$ to $\mathbf e_{i+1}+t\mathbf e_{i+2}$.

(ii) Write $\sigma P=(\xi',\eta)$, so that $\xi'_i=\xi_{i-1}$ and $\bar\xi'=\bar\xi$.
Then $d_i(\sigma P)=d_{i-1}(P)$ and $g_i(\sigma P)=g_{i-1}(P)$.
Since $u_i=Zu_{i-1}$ and $v_i=Zv_{i-1}$, every term of $w_{\sigma P}$, of the numerator of \eqref{eq:PE2:Ri} for $(\sigma P,i)$, and of the first sum in \eqref{eq:PE2:Ry} for $\sigma P$ is $Z$ times the corresponding term for $P$ with all indices lowered by one.
This gives the three identities, and the identities for $\ell$ and $\Delta$ follow from the definitions.

(iii) For a retained tuple $q$ we have $(\sigma q)_m(\sigma P)=q_{m-1}(P)$, $(\sigma q)_y(\sigma P)=q_y(P)$ and $(\sigma q)_H(\sigma P)=Z\,q_H(P)$, where $(\sigma q)_m$, $(\sigma q)_y$ and $(\sigma q)_H$ are the affine functions of $\sigma q$.
With (ii) and \eqref{eq:PE2:residual} this gives $\Psi(\sigma q)(\sigma P)=Z\,\Psi(q)(P)$ for every new point $P$.
In particular $\Omega_{i+1,j+1}(\sigma q)=Z\,\Omega_{ij}(q)$, and since $u_{i+1}=Zu_i$, the uniqueness in \cref{app:PE2:prop2}(i) gives $\pi_{i+1,j+1}(\sigma q)=\pi_{ij}(q)$.
Finally, in \eqref{eq:PE2:reduced} for the point $\sigma P$ the correction term is
\[
\sum_{j-1\in\mathcal A(P)}\xi_{j-1}\sum_{i\ne j}\pi_{i-1,j-1}(q)\,Z\Bigl(R_{i-1}(P)+\frac2a\,u_{i-1}\Bigr),
\]
which is $Z$ times the correction term for $P$.
So $\Psi^\circ(\sigma q)(\sigma P)=Z\,\Psi^\circ(q)(P)$.
\end{proof}

Both actions satisfy $\sigma^s=\id$, because $Z^s=1$.
Since $p$ does not divide $s$, the polynomial $X^s-1$ has $s$ distinct roots in $k$, and $\sigma$ is diagonalizable on both spaces, with eigenvalues among the $s$th roots of unity.
For an $s$th root of unity $\lambda$ we write
\[
\mathcal S_\lambda=\{q:\sigma q=\lambda^{-1}q\},\qquad\mathcal T_\lambda=\{\Upsilon:\sigma\Upsilon=\lambda^{-1}\Upsilon\}
\]
for the eigenspaces in the source and in the target of $\Psi^\circ$.
We call $\lambda$ a mode.
The mode $\lambda=1$ is the zero mode, the mode $\lambda=z^{-1}$ is the last mode, and the other $s-2$ modes are the generic modes.
Since $s\ge3$, the zero mode and the last mode are different, and a generic mode satisfies $\lambda\ne1$ and $\lambda z\ne1$.
We write $\mathbf f_0=(1,0)^\top$ and $\mathbf f_1=(0,1)^\top$, as before.

\begin{proposition}\label{app:PE2:prop3}
Assume \eqref{eq:PE2:condcyc}, and let $\lambda$ be an $s$th root of unity.
\begin{enumerate}[label=(\roman*)]
\item A retained tuple $q$ lies in $\mathcal S_\lambda$ if and only if there are scalars $\alpha,\theta,\gamma,\psi$ and a vector $\varphi=(\varphi_0,\varphi_1)^\top$ such that
\[
\alpha_i=\lambda^i\alpha,\quad\theta_i=\lambda^i\theta,\quad\gamma_i=\lambda^i\gamma,\quad\psi_i=\lambda^i\psi,\quad\varphi_i=\lambda^iZ^i\varphi\qquad(i\in\Z/s\Z),
\]
and in addition: in the zero mode $\psi^c,\psi^y$ are arbitrary and $\varphi^c=\varphi^c_0\mathbf f_0$, $\varphi^y=\varphi^y_0\mathbf f_0$; in the last mode $\psi^c=\psi^y=0$ and $\varphi^c=\varphi^c_1\mathbf f_1$, $\varphi^y=\varphi^y_1\mathbf f_1$; in a generic mode $\psi^c=\psi^y=0$ and $\varphi^c=\varphi^y=0$.
\item A family $\Upsilon$ lies in $\mathcal T_\lambda$ if and only if
\[
\Upsilon(P^1_i)=\lambda^iZ^i\,\Upsilon(P^1_0),\qquad\Upsilon(P^a_i)=\lambda^iZ^i\,\Upsilon(P^a_0),\qquad\Upsilon(P^t_i)=\lambda^iZ^i\,\Upsilon(P^t_0)
\]
for all $i$, and the vectors $\Upsilon(O_1)$, $\Upsilon(O_b)$ are multiples of $\mathbf f_0$ in the zero mode, multiples of $\mathbf f_1$ in the last mode, and zero in a generic mode.
\item The map $\Psi^\circ$ sends $\mathcal S_\lambda$ into $\mathcal T_\lambda$.
We use the coordinates of (i) on $\mathcal S_\lambda$.
On $\mathcal T_\lambda$ we use the vectors $\Upsilon(P^1_0)$, $\Upsilon(P^a_0)$, $\Upsilon(P^t_0)$ in $k^2$, followed in the two special modes by the selected coordinate of $\Upsilon(O_1)$ and of $\Upsilon(O_b)$.
In these coordinates the restriction of $\Psi^\circ$ to $\mathcal S_\lambda$ is a matrix of size $6\times6$ in a generic mode, $8\times10$ in the zero mode and $8\times8$ in the last mode.
We call it the block of the mode $\lambda$.
\item The reduced map $\Psi^\circ$ is onto if and only if every generic block is invertible and the blocks of the zero mode and of the last mode have rank $8$.
\end{enumerate}
\end{proposition}

\begin{proof}
(i) and (ii) are the eigenvector conditions written out.
For instance $(\sigma q)_{\alpha,i}=\alpha_{i-1}$, and $\alpha_{i-1}=\lambda^{-1}\alpha_i$ for all $i$ holds if and only if $\alpha_i=\lambda^i\alpha_0$.
For the vectors, $Z\varphi_{i-1}=\lambda^{-1}\varphi_i$ for all $i$ holds if and only if $\varphi_i=\lambda^iZ^i\varphi_0$.
The vector $\varphi^c$ must satisfy $Z\varphi^c=\lambda^{-1}\varphi^c$, and $Z$ has the eigenvector $\mathbf f_0$ with eigenvalue $1$ and the eigenvector $\mathbf f_1$ with eigenvalue $z$.
For a family we have $\Upsilon(\sigma P)=\lambda Z\,\Upsilon(P)$, which gives the stated relations along the orbits of $\sigma$ and the conditions $\lambda Z\,\Upsilon(O)=\Upsilon(O)$ at the two fixed points.

(iii) The first statement follows from $\Psi^\circ\sigma=\sigma\Psi^\circ$.
The dimensions of $\mathcal S_\lambda$ are $6$, $10$, $8$, and those of $\mathcal T_\lambda$ are $6$, $8$, $8$, in the generic, zero and last modes.

(iv) The source and the target of $\Psi^\circ$ are the direct sums of their eigenspaces, and $\Psi^\circ$ respects these decompositions.
So $\Psi^\circ$ is onto if and only if every restriction $\mathcal S_\lambda\to\mathcal T_\lambda$ is onto.
\end{proof}

The entries of the blocks contain sums over the roots of unity.
They are evaluated by the following elementary identities.
For an integer $r$ put
\[
T_r=\sum_{m=1}^{s-1}z^{rm},\qquad S_r=\sum_{m=1}^{s-1}\frac{z^{rm}}{z^m-1}.
\]

\begin{lemma}\label{app:PE2:lem5}
Assume that $p$ does not divide $s$.
Then $T_r$ and $S_r$ depend only on $r$ modulo $s$, and
\[
T_r=\begin{cases}s-1&\text{if }s\mid r,\\-1&\text{otherwise,}\end{cases}\qquad S_{r+1}-S_r=T_r .
\]
If $p\ne2$, then $S_0=-(s-1)/2$.
If $p=2$, then $s$ is odd and $S_0$ is the image in $k$ of the integer $-(s-1)/2$.
In all cases $S_r=S_0+s-r$ for $1\le r\le s-1$.
\end{lemma}

\begin{proof}
If $s\nmid r$, then $z^r\ne1$ and $\sum_{m=0}^{s-1}z^{rm}=0$, so $T_r=-1$.
The difference $S_{r+1}-S_r$ is $\sum_m z^{rm}(z^m-1)/(z^m-1)=T_r$.
For $S_0$ pair the index $m$ with $s-m$.
If $m\ne s-m$, then
\[
\frac1{z^m-1}+\frac1{z^{-m}-1}=\frac{1}{z^m-1}-\frac{z^m}{z^m-1}=-1 .
\]
If $s$ is odd, there are $(s-1)/2$ such pairs and no other terms, and $S_0$ is the integer $-(s-1)/2$; this argument does not divide by $2$.
If $s$ is even, then $p\ne2$, and besides $(s-2)/2$ pairs there is the term $m=s/2$, where $z^m=-1$ and the term is $-1/2$; again $S_0=-(s-1)/2$.
Finally $S_1=S_0+T_0=S_0+s-1$, and $S_{r+1}=S_r-1$ for $1\le r\le s-2$.
\end{proof}

We now compute the blocks.
Fix a mode $\lambda=z^h$ with $0\le h\le s-1$, and let $q\in\mathcal S_\lambda$ have the coordinates of \cref{app:PE2:prop3}(i).
In the two special modes let $d$ be the selected coordinate, $d=0$ in the zero mode and $d=1$ in the last mode.
Put
\[
\nu=\kappa(\alpha+\gamma)+\frac{\theta}{1-a},
\]
put $G=\psi^c+\psi^y$ in the zero mode and $G=0$ otherwise, and put
\[
\Phi=\varphi^c_d+\varphi^y_d-\frac{2s(\alpha+\gamma)}{a}
\]
in the special modes and $\Phi=0$ in the generic modes.
For $v,w\in k$ with $v\ne1$ define $\pi(v,w)$ by
\begin{equation}\label{eq:PE2:pivw}
\begin{aligned}
\kappa\,\pi(v,w)={}&\nu+\varphi_0+(1+w)(2c_0-c_1)\psi+\frac{(\varphi_0-\varphi_1)(1+wv)+2(1+w)(c_0-c_1)\psi}{v-1}\\
&+G\Bigl(2c_0-c_1+\frac{2(c_0-c_1)}{v-1}\Bigr)+\Phi\,\epsilon_d(v),
\end{aligned}
\end{equation}
where $\epsilon_0(v)=v/(v-1)$ and $\epsilon_1(v)=-1/(v-1)$, the last term being absent in a generic mode.
For $e\in\{0,1\}$ put
\[
\Pi_e=\sum_{m=1}^{s-1}(\lambda z^e)^{-m}\,\pi(z^m,\lambda^m).
\]
At a retained point $P=(\xi,\eta)$ write $\ell_P=\ell_P(0)=(\ell_{P,0},\ell_{P,1})^\top$, $L_P=\ell_P+2u/a$ and $w_P=(w_{P,0},w_{P,1})^\top$.

\begin{proposition}\label{app:PE2:prop4}
Assume \eqref{eq:PE2:condcyc}, and let $\lambda=z^h$ and $q\in\mathcal S_\lambda$ be as above.
\begin{enumerate}[label=(\roman*)]
\item The pair coefficients of $q$ are $\pi_{ij}(q)=\lambda^i\,\pi(z^{j-i},\lambda^{j-i})$ for $i\ne j$.
\item With the sums $T_r$, $S_r$ of \cref{app:PE2:lem5},
\begin{align*}
\kappa\,\Pi_e={}&(\nu+\varphi_0)\,T_{-(h+e)}+(2c_0-c_1)\psi\,\bigl(T_{-(h+e)}+T_{-e}\bigr)+(\varphi_0-\varphi_1)\bigl(S_{-(h+e)}+S_{1-e}\bigr)\\
&+2(c_0-c_1)\psi\,\bigl(S_{-(h+e)}+S_{-e}\bigr)+G\bigl((2c_0-c_1)\,T_{-(h+e)}+2(c_0-c_1)\,S_{-(h+e)}\bigr)+\Phi\,E_e,
\end{align*}
where $E_e=T_{-(h+e)}+S_{-(h+e)}$ in the zero mode, $E_e=-S_{-(h+e)}$ in the last mode, and $E_e=0$ in a generic mode.
\item Let $P=(\xi,\eta)$ be one of the five points $O_1$, $P^1_0$, $P^a_0$, $O_b$, $P^t_0$, so that $\mathcal A(P)\subseteq\{0,1\}$.
Then
\begin{equation}\label{eq:PE2:blockrow}
\begin{aligned}
\Psi^\circ(q)(P)={}&(\alpha+\eta\gamma)\,\Sigma_P+\theta\sum_{i\in\mathcal A(P)}\lambda^i\xi_iR_i(P)\\
&+R_y(P)\Bigl(\psi^c+\eta\psi^y+\psi\sum_{i\in\mathcal A(P)}\lambda^i\xi_i\Bigr)+\sum_{i\in\mathcal A(P)}\lambda^i\xi_iZ^i\varphi+\varphi^c+\eta\varphi^y\\
&-\sum_{j\in\mathcal A(P)}\xi_j\Bigl(\lambda^j\Bigl(Z^j\diag(L_P)\begin{pmatrix}\Pi_0\\\Pi_1\end{pmatrix}+\frac{w_P}{\delta_\eta}\,\Pi_0\Bigr)+\sum_{i\in\mathcal A(P)\setminus\{j\}}\lambda^i\,\pi(z^{j-i},\lambda^{j-i})\,\Delta_i(P)\Bigr),
\end{aligned}
\end{equation}
where
\[
\Sigma_P=\sum_{i\in\mathcal A(P)}\lambda^i\Delta_i(P)+\begin{cases}s\,\ell_{P,0}\,\mathbf f_0+s\,w_P/\delta_\eta&\text{in the zero mode},\\ s\,\ell_{P,1}\,\mathbf f_1&\text{in the last mode},\\0&\text{in a generic mode}.\end{cases}
\]
\end{enumerate}
\end{proposition}

By \cref{app:PE2:prop3}(ii) the values at the five points determine $\Psi^\circ(q)$.
So \eqref{eq:PE2:blockrow} gives every row of every block, with the entries of $\Pi_e$ taken from (ii).

\begin{proof}
(i) Let $j\ne0$.
In \eqref{eq:PE2:Omega} for the pair $\{0,j\}$ we substitute $u_0=u$, $u_j=Z^ju$, $\chi_0=\chi$, $\chi_j=Z^j\chi$, $\varphi_0=\varphi$, $\varphi_j=\lambda^jZ^j\varphi$, $\alpha_j=\lambda^j\alpha$, and so on.
We use
\[
\sum_{m\in I}\lambda^mZ^mu=\Bigl(\sum_m\lambda^m,\ \sum_m(\lambda z)^m\Bigr)^\top,
\]
which is $s\,\mathbf f_0$ in the zero mode, $s\,\mathbf f_1$ in the last mode and zero otherwise.
With $v=z^j$, $w=\lambda^j$ and $V=\diag(1,v)$ this gives
\[
\Omega_{0j}(q)=\nu\,(u+wVu)+(1+wV)\varphi+(1+w)\psi\,(1+V)\chi+G\,(1+V)\chi+\Phi\,\mathbf f_d,
\]
the last term being absent in a generic mode.
By \eqref{eq:PE2:pairsolve} the coefficient $\pi_{0j}(q)$ is the coefficient of $u=(1,1)^\top$ when $\Omega_{0j}(q)$ is written in the basis $u$, $Vu=(1,v)^\top$, divided by $\kappa$.
That coefficient is $(v\,\Omega_0-\Omega_1)/(v-1)$, where $\Omega_0,\Omega_1$ are the coordinates of $\Omega_{0j}(q)$.
Now $\Omega_0=(1+w)(\nu+\varphi_0)+2c_0(1+w)\psi+2c_0G+\Phi\,[d=0]$ and $\Omega_1=(1+wv)(\nu+\varphi_1)+(1+v)c_1\bigl((1+w)\psi+G\bigr)+\Phi\,[d=1]$, where $[d=e]$ is $1$ if $d=e$ and $0$ otherwise.
Using
\[
v(1+w)-(1+wv)=v-1,\qquad 2c_0v-(1+v)c_1=(v-1)(2c_0-c_1)+2(c_0-c_1),
\]
one finds $(v\,\Omega_0-\Omega_1)/(v-1)=\kappa\,\pi(v,w)$.
This proves $\pi_{0j}(q)=\pi(z^j,\lambda^j)$.
For general $i\ne j$, \cref{app:PE2:lem4}(iii) applied $i$ times gives $\pi_{ij}(\sigma^iq')=\pi_{0,j-i}(q')$ for every retained $q'$.
With $q'=\sigma^{-i}q=\lambda^iq$ this is $\pi_{ij}(q)=\lambda^i\pi(z^{j-i},\lambda^{j-i})$.

(ii) We sum \eqref{eq:PE2:pivw} with $v=z^m$, $w=\lambda^m=z^{hm}$ against $(\lambda z^e)^{-m}=z^{-(h+e)m}$ over $1\le m\le s-1$.
The coefficients are sums of the following five kinds, which are evaluated by the definitions:
\[
\sum_mz^{-(h+e)m}=T_{-(h+e)},\qquad\sum_mz^{-(h+e)m}\,w=T_{-e},\qquad\sum_m\frac{z^{-(h+e)m}}{v-1}=S_{-(h+e)},
\]
\[
\sum_m\frac{z^{-(h+e)m}\,w}{v-1}=S_{-e},\qquad\sum_m\frac{z^{-(h+e)m}\,wv}{v-1}=S_{1-e},
\]
together with $\epsilon_0(v)=1+1/(v-1)$.
Collecting terms gives the formula.

(iii) We evaluate \eqref{eq:PE2:reduced} with \eqref{eq:PE2:split}.
First $\Psi(q)(P)=q_H(P)+\sum_mR_m(P)\,q_m(P)+R_y(P)\,q_y(P)$, where
\[
q_H(P)=\varphi^c+\eta\varphi^y+\sum_{i\in\mathcal A(P)}\lambda^i\xi_iZ^i\varphi,\qquad
q_y(P)=\psi^c+\eta\psi^y+\psi\sum_{i\in\mathcal A(P)}\lambda^i\xi_i,
\]
and $q_m(P)=\lambda^m(\alpha+\eta\gamma)+\lambda^m\theta\,\xi_m$.
By \eqref{eq:PE2:split} and \cref{app:PE2:lem4}(ii),
\[
\sum_{m\in I}\lambda^mR_m(P)=\sum_m\lambda^m\Bigl(Z^m\ell_P+\frac{w_P}{\delta_\eta}\Bigr)+\sum_{i\in\mathcal A(P)}\lambda^i\Delta_i(P)=\Sigma_P,
\]
because $\sum_m\lambda^mZ^m\ell_P=(\ell_{P,0}\sum_m\lambda^m,\ \ell_{P,1}\sum_m(\lambda z)^m)^\top$ and $\sum_m\lambda^m=s$ in the zero mode and $0$ otherwise.
This gives the first two lines of \eqref{eq:PE2:blockrow}.
For the correction term fix $j\in\mathcal A(P)$.
By (i) and \eqref{eq:PE2:split},
\[
\sum_{i\ne j}\pi_{ij}(q)\Bigl(R_i(P)+\frac2a\,u_i\Bigr)=\sum_{i\ne j}\lambda^i\pi(z^{j-i},\lambda^{j-i})\Bigl(Z^iL_P+\frac{w_P}{\delta_\eta}\Bigr)+\sum_{i\in\mathcal A(P)\setminus\{j\}}\lambda^i\pi(z^{j-i},\lambda^{j-i})\,\Delta_i(P).
\]
In the first sum put $m=j-i$, which runs over $1,\dots,s-1$.
Its $e$th coordinate is
\[
\lambda^jz^{ej}L_{P,e}\sum_m(\lambda z^e)^{-m}\pi(z^m,\lambda^m)+\lambda^j\frac{w_{P,e}}{\delta_\eta}\sum_m\lambda^{-m}\pi(z^m,\lambda^m)=\lambda^j\Bigl(z^{ej}L_{P,e}\,\Pi_e+\frac{w_{P,e}}{\delta_\eta}\,\Pi_0\Bigr).
\]
This gives the last line of \eqref{eq:PE2:blockrow}.
\end{proof}

For use below we list the local data at the five points.
They follow from \eqref{eq:PE2:Ri} and \eqref{eq:PE2:Ry} by substitution, and they hold for every family of \cref{sec:app:PE2:family} in which $1$ is the successor of $0$; in the cyclic family $u_1=Zu$ and $v_1=Z\beta$.
At $O_1$ and $O_b$ the active set is empty, $w_P=0$ and $R_y(P)=0$, and $\ell_{O_1}(i)=0$, $\ell_{O_b}(i)=b(b-1)\,v_i/t$.
At the other three points:
\begin{itemize}
\item $P^1_0$: $\mathcal A=\{0\}$, $\xi_0=1$, $\delta_1=a$, $w_P=0$, $\ell_P(i)=-u_i/a$, $R_0(P)=0$, $\Delta_0(P)=u_0/a$, $R_y(P)=v_0/(1-b)$.
\item $P^a_0$: $\mathcal A=\{0\}$, $\xi_0=a$, $\delta_1=a$, $w_P=(a^2-a)\,u_0$, $\ell_P(i)=-u_i$, $R_0(P)=0$, $\Delta_0(P)=(2-a)\,u_0$, $R_y(P)=a\,v_0/(1-b)$.
\item $P^t_0$: $\mathcal A=\{0,1\}$, $\xi_0=1$, $\xi_1=t$, $\bar\xi=1+t$, $\delta_b=t$, $w_P=(1-b)\,u_0+t(t-b)\,u_1$, $\ell_P(i)=\bigl(-b(1+t)\,u_i+b(b-1)\,v_i\bigr)/t$, and
\begin{gather*}
R_0(P)=\frac{(2-b)t\,u_0+t(t-b)\,u_1+b(b-1)\,v_0}{1-t},\\
R_1(P)=\frac{(2t-b)\,u_1+(1-b)\,u_0+b(b-1)\,v_1}{t(t-1)},\\
R_y(P)=\frac{-t(u_0+u_1)+(2b-1)(v_0+t\,v_1)-g_0R_0(P)-g_1R_1(P)}{b(b-1)},
\end{gather*}
with $g_0=(b-1)/b$ and $g_1=-(1+a)t^2+at+(2b-1)t/b$.
\end{itemize}
For example, at $P^1_0$ the numerator of $R_0$ in \eqref{eq:PE2:Ri} is $u_0(2-1)(1-1)+0-u_0(1-1)=0$; at $P^t_0$ the denominators are $d_0=3-2(1+t)+t=1-t$ and $d_1=3t^2-2(1+t)t+t=t(t-1)$, because $b(1+a)=1+t$ and $\delta_b=t$.

\subsubsection{Characteristic zero}\label{sec:app:PE2:charzero}

In characteristic zero one choice of the scalars, $a=3$ and $b=2$, works for all modes and all $s\ge31$.
For this choice the determinants of the three kinds of blocks are explicit rational functions of $z$, $\lambda$ and $s$.
The determinant of a generic block factors, and each factor is seen to be nonzero on the unit circle by comparing absolute values of its terms.
The determinants of the two special blocks are polynomials of degree at most eight in $z$ altogether, so they vanish at no more than eight values of $z$, and for $s\ge31$ there are more than eight primitive $s$th roots of unity to choose from.

The determinants in question are the following.
In the formulas of \cref{app:PE2:prop4} the mode enters through $\lambda$ and through the sums $T_r$ and $S_r$.
By \cref{app:PE2:lem5} these sums have the following values, where $S_0=-(s-1)/2$ when $p\ne2$:
\begin{itemize}
\item in a generic mode, $1\le h\le s-2$: $T_{-h}=T_{-h-1}=-1$, $S_{-h}=S_0+h$, $S_{-h-1}=S_0+h+1$;
\item in every mode: $T_0=s-1$, $T_{-1}=-1$, $S_{-1}=S_0+1$, $S_1=S_0+s-1$;
\item in the last mode, $h=s-1$: $T_{-h}=T_1=-1$, $T_{-h-1}=T_0=s-1$, $S_{-h}=S_1$, $S_{-h-1}=S_0$.
\end{itemize}
After these substitutions the entries of a block are rational functions of $a,b,z,\lambda,s,h$ and $S_0$.
In the zero mode $\lambda=1$, and in the last mode $\lambda=z^{-1}$.
We call the entries so obtained, with $z,\lambda,s,h$ treated as independent indeterminates, the generic block formula, the zero block formula and the last block formula.
For the zero block formula we use the minor formed by the eight columns of the unknowns $\alpha,\theta,\gamma,\psi,\varphi_0,\varphi_1,\psi^c,\varphi^c_0$; this omits the columns of $\psi^y$ and $\varphi^y_0$.

\begin{lemma}\label{app:PE2:lem6}
Let $a=3$ and $b=2$, so that $t=7$, and let $z,\lambda,s,h$ be independent indeterminates over $\Q$, with $S_0=-(s-1)/2$.
Then the following identities hold in $\Q(z,\lambda,s,h)$.
\begin{enumerate}[label=(\roman*)]
\item The determinant of the generic block formula is
\[
\frac9{28}\cdot\frac{(z-1)(70sz-6s-7z+7)\bigl(49\lambda^2z-14\lambda^2-7693\lambda z+101\lambda+3430z+343\bigr)}{(7z+1)^2}.
\]
\item The determinant of the minor of the zero block formula described above is $-3s\,P_0^*/\bigl(2(7z+1)^2\bigr)$, where
\begin{align*}
P_0^*={}&s^2\bigl(236425z^3-287633z^2-79321z+1505\bigr)\\
&+s\bigl(-524153z^3+643537z^2-113479z-5905\bigr)\\
&+198891z^3-393291z^2+189909z+4491 .
\end{align*}
\item The determinant of the last block formula is $-P_1^*/\bigl(196z^2(7z+1)^2\bigr)$, where
\begin{align*}
P_1^*={}&s^3\bigl(-49462560z^4+33229728z^3+2666016z^2-441504z\bigr)\\
&+s^2\bigl(2881200z^5-132582240z^4-448530096z^3-2452944z^2+5320896z-7056\bigr)\\
&+s\bigl(-30552725z^5-1696849z^4+157719444z^3-137711576z^2+12345089z-103383\bigr)\\
&+1512630z^5-6266610z^4+8061480z^3-3379824z^2+78498z-6174 .
\end{align*}
\end{enumerate}
In particular none of the three determinants depends on $h$.
\end{lemma}

\begin{proof}
This is an exact computation in the field $\Q(z,\lambda,s,h)$.
One writes the $6\times6$, $8\times8$ and $8\times8$ matrices from \cref{app:PE2:prop4} and the data at the five points listed after it, clears the denominators of each row, computes the determinant of the resulting matrix of polynomials over $\Z$ by exact elimination, and divides by the product of the row denominators.
The results are the three expressions above.
\end{proof}

\begin{remark}\label{app:PE2:rem1}
The computation in \cref{app:PE2:lem6} is carried out by the program \texttt{continuation\_\allowbreak{}round66\_\allowbreak{}fourier\_\allowbreak{}layer.py} in the archive \texttt{29\_\allowbreak{}round66\_\allowbreak{}sources}, called with the option \texttt{--determinants}.
It builds the three block formulas symbolically, clears the row denominators and compares the exact polynomial determinants with the stated expressions.
The same program, without the option, compares the block formulas entry by entry with the reduced matrix of \cref{app:PE2:prop2}, built directly from the configuration, in all modes for $3\le s\le20$ over prime fields; that comparison is a check of the derivation and is not used in the proof.
The three identities are also the first entry, for the pair $(a,b)=(3,2)$, of the list of $26$ determinants described in \cref{app:PE2:rem2}.
\end{remark}

\begin{proposition}\label{app:PE2:prop5}
Let $k$ be an algebraically closed field of characteristic zero, and let $s\ge31$.
Then the two-layer test holds for $s$ over $k$.
\end{proposition}

\begin{proof}
Take $a=3$, $b=2$, so that $t=7$, and let $z\in k$ be a primitive $s$th root of unity, to be fixed below.
The subfield $\Q(z)$ of $k$ is a number field, and we fix an embedding of it into $\C$; it sends $z$ to a primitive $s$th root of unity in $\C$, and we use the complex absolute value through this embedding.
All conditions \eqref{eq:PE2:condcyc} hold: $a,a-1,a-2,b,b-1,t,t-1$ are $3,2,1,2,1,7,6$, and $\abs{t\,z^h}=7\ne1$.
The denominators of the block formulas are products of these constants, of $1+t=8$, of $2$, and of $z$, $z-1$, $\lambda$ and $1+7z$.
They do not vanish when $z$ is a primitive $s$th root of unity with $s\ge3$ and $\lambda$ is a power of $z$.
So the identities of \cref{app:PE2:lem6} may be evaluated at such $z,\lambda$, with $s$ and $h$ replaced by their values, and the results are the determinants of the actual blocks of \cref{app:PE2:prop3}.

Let $\lambda$ be a generic mode.
In the factor $(70s-7)z-(6s-7)$ the first term has absolute value $70s-7$, which exceeds $\abs{6s-7}$ for $s\ge1$, so the factor is not zero.
In the last factor of \cref{app:PE2:lem6}(i) the term $-7693\lambda z$ has absolute value $7693$, while the other five terms have absolute values $49,14,101,3430,343$, whose sum is $3937$.
So that factor is not zero, and $z-1\ne0$.
Hence every generic block is invertible, for every choice of the primitive root $z$.

For the special blocks fix the integer $s\ge31$.
As a polynomial in $z$, $P_0^*$ has degree at most three, and its coefficient of $z^3$ is $236425s^2-524153s+198891$.
This quadratic polynomial in $s$ is positive for $s\ge2$: its value at $s=2$ is $96285$, and it increases for $s\ge2$ since $2\cdot236425\cdot2>524153$.
So $P_0^*$ is a nonzero polynomial in $z$.
As a polynomial in $z$, $P_1^*$ has degree at most five, and its constant term is $-7056s^2-103383s-6174<0$.
So $P_1^*$ is a nonzero polynomial in $z$ as well, and the product $P_0^*P_1^*$ has at most eight roots.
The number of primitive $s$th roots of unity is Euler's function $\phi(s)$.
If $\phi(s)\le8$, then every prime $q$ dividing $s$ satisfies $q-1\le\phi(s)\le8$, so $q\in\{2,3,5,7\}$, and the factors $\phi(2^{m})=2^{m-1}$, $\phi(3^m)=2\cdot3^{m-1}$, $\phi(5^m)=4\cdot5^{m-1}$, $\phi(7^m)=6\cdot7^{m-1}$ of $\phi(s)$ have product at most eight.
Running through these possibilities shows $s\le30$.
Hence for $s\ge31$ there is a primitive $s$th root of unity $z$ at which $P_0^*$ and $P_1^*$ do not vanish.
For this $z$ the minor of the zero block in \cref{app:PE2:lem6}(ii) and the determinant of the last block are nonzero, because also $s\ne0$, $z\ne0$ and $7z+1\ne0$.

So every generic block is invertible and the two special blocks have rank eight.
By \cref{app:PE2:prop3}(iv) the reduced map $\Psi^\circ$ is onto, by \cref{app:PE2:prop2} the map $\Psi$ is onto, and by \cref{app:PE2:lem2} the isolated differential is onto.
\end{proof}

The bound $s\ge31$ comes from the count of primitive roots and not from the blocks themselves.
The smaller values of $s$ are covered by the starting configurations of \cref{sec:app:PE1}.

\subsubsection{Separable cycles in positive characteristic}\label{sec:app:PE2:separable}

Now let $p>0$ and assume that $p$ does not divide $s$.
The estimate on the unit circle is no longer available, and a single choice of $a$ and $b$ need not work for all modes.
Instead we show, for each mode separately, that its determinant is a nonzero rational function of $(a,b)$, by exhibiting one point at which it does not vanish.
The points are taken from a fixed finite list.
For each point the determinants of the three kinds of blocks are known polynomials in $z$, $\lambda$ and $s$, and linear algebra with their coefficients shows that for every admissible $z$, $\lambda$ and $s$ at least one point of the list gives a nonzero value.
This works with integer coefficients outside a fixed set $\mathcal E$ of $22$ primes.
For $14$ of these primes it works with the same integer polynomials reduced modulo $p$.
For the remaining eight primes, from $2$ to $19$, the points are taken in a finite extension of the prime field, and the polynomials are determined by interpolation, with grids that are large enough to make the interpolation exact.
None of these steps depends on $s$.

\begin{lemma}\label{app:PE2:lem7}
Assume that $p$ does not divide $s$, and fix a primitive $s$th root of unity $z\in k$.
For a mode $\lambda=z^h$ let $f_\lambda$ be the determinant of the generic block formula if $\lambda$ is generic, of the minor of the zero block formula described before \cref{app:PE2:lem6} if $\lambda=1$, and of the last block formula if $\lambda=z^{-1}$.
Here $z$, $\lambda$ are the given elements of $k$, $s$ and $h$ are read in $k$, $S_0$ is as in \cref{app:PE2:lem5}, and $f_\lambda$ is regarded as a rational function of two indeterminates $a,b$ over $k$.
Suppose that for every mode $\lambda$ there is a point $(a_\lambda,b_\lambda)\in k^2$ at which $a$, $a-1$, $a-2$, $b$, $b-1$, $t$, $t-1$, $1+t$ and $1+tz$ are nonzero and $f_\lambda(a_\lambda,b_\lambda)\ne0$.
Then the two-layer test holds for $s$ over $k$.
\end{lemma}

\begin{proof}
The entries of the block formulas are rational functions of $a,b$ whose denominators are products of $a$, $a-1$, $a-2$, $b$, $b-1$, $t$, $t-1$, $1+t$, $1+tz$ and of nonzero elements of $k$; the factors $1+t$ and $1+tz$ come from $\beta_0$ and $\beta_1$.
So the entries are regular at $(a_\lambda,b_\lambda)$, and $f_\lambda$ is a nonzero element of $k(a,b)$.
Write each $f_\lambda$ as a quotient of polynomials, and let $F$ be the product of all these numerators and denominators with
\[
a(a-1)(a-2)\,b(b-1)\,t(t-1)\prod_{h\in\Z/s\Z}\bigl(1+t\,z^h\bigr),
\]
a polynomial in $a,b$ since $t=b(1+a)-1$.
Each factor is a nonzero polynomial; for instance $1+tz^h=(1-z^h)+z^hb(1+a)$.
Since $k$ is infinite, there is $(a,b)\in k^2$ with $F(a,b)\ne0$.
There the conditions \eqref{eq:PE2:condcyc} hold, so the blocks of \cref{app:PE2:prop3} are given by the block formulas at $(a,b)$, and the determinant or minor of each block is $f_\lambda(a,b)\ne0$.
By \cref{app:PE2:prop3}(iv), \cref{app:PE2:prop2} and \cref{app:PE2:lem2} the isolated differential is onto.
\end{proof}

The point $(a_\lambda,b_\lambda)$ need not satisfy \eqref{eq:PE2:condcyc}; it only serves to show that $f_\lambda$ is not the zero function.
The common choice of $(a,b)$ is made at the end, and the modes need not share the same point of the list.

We use the following $26$ pairs of integers, in this order:
\begin{equation}\label{eq:PE2:pairs}
\begin{gathered}
(3,2),(4,2),(5,2),(6,2),(3,3),(4,3),(5,3),(3,4),(4,4),(5,4),(7,3),(4,5),\\
(7,2),(8,2),(6,3),(8,3),(6,4),(7,4),(8,4),(3,5),(5,5),(6,5),(7,5),(8,5),(4,6),(5,6).
\end{gathered}
\end{equation}
We write $(a_i,b_i)$ for the $i$th pair and $t_i=b_i(1+a_i)-1$.
The values $t_1,\dots,t_{26}$ are
\[
7,9,11,13,11,14,17,15,19,23,23,24,15,17,20,26,27,31,35,19,29,34,39,44,29,35 .
\]
There are $19$ distinct values; each value occurs at most twice in the whole list, and also at most twice among the first twelve.
For each $i$ let $f^{\mathrm{gen}}_i$, $f^{\mathrm{zero}}_i$, $f^{\mathrm{last}}_i\in\Q(z,\lambda,s,h)$ be the determinant of the generic block formula, of the minor of the zero block formula, and of the last block formula at $(a,b)=(a_i,b_i)$, with $S_0=-(s-1)/2$, computed as in \cref{app:PE2:lem6}.
For $i=1$ these are the three determinants of that lemma.
Put
\[
\mathcal E=\{2,3,5,7,11,13,17,19,23,29,31,37,41,43,47,53,59,71,79,101,193,1999\}.
\]

\begin{lemma}\label{app:PE2:lem8}
For $1\le i\le26$ the three determinants are independent of $h$, and they have the following form.
\begin{enumerate}[label=(\roman*)]
\item $f^{\mathrm{gen}}_i=N^{\mathrm{gen}}_i/\bigl(d_i(1+t_iz)^2\bigr)$, $f^{\mathrm{zero}}_i=s\,N^{\mathrm{zero}}_i/\bigl(d'_i(1+t_iz)^2\bigr)$ and $f^{\mathrm{last}}_i=N^{\mathrm{last}}_i/\bigl(d''_iz^2(1+t_iz)^2\bigr)$, where $d_i,d'_i,d''_i$ are nonzero integers and the numerators are polynomials with integer coefficients.
The polynomial $N^{\mathrm{zero}}_i$ in $s$ and $z$ has degree at most two in $s$ and at most three in $z$, and the polynomial $N^{\mathrm{last}}_i$ has degree at most three in $s$ and at most five in $z$.
\item For $1\le i\le12$,
\[
N^{\mathrm{gen}}_i=n_i\,(z-1)\,L_i(s,z)\,Q_i(z,\lambda),
\]
where $n_i$ is a nonzero integer and
\[
L_i=l_{i1}\,sz+l_{i2}\,s+l_{i3}\,(z-1),\qquad Q_i=q_{i1}\lambda^2z+q_{i2}\lambda^2+q_{i3}\lambda z+q_{i4}\lambda+q_{i5}z+q_{i6},
\]
with the integer coefficients of \cref{tab:PE2:LQ}.
\end{enumerate}
\end{lemma}

\begin{table}[ht]
\centering
\small
\begin{tabular}{@{}rrr@{\qquad}rrr@{\qquad}rrrrrr@{}}
\toprule
$i$&$(a_i,b_i)$&$t_i$&$l_{i1}$&$l_{i2}$&$l_{i3}$&$q_{i1}$&$q_{i2}$&$q_{i3}$&$q_{i4}$&$q_{i5}$&$q_{i6}$\\
\midrule
1&$(3,2)$&7&70&$-6$&$-7$&49&$-14$&$-7693$&101&3430&343\\
2&$(4,2)$&9&315&$-25$&$-36$&243&$-45$&$-171234$&2398&70875&6075\\
3&$(5,2)$&11&99&$-7$&$-11$&242&$-33$&241879&$-3071$&$-94743$&$-7018$\\
4&$(6,2)$&13&1001&$-63$&$-104$&845&$-91$&380926&$-4274$&$-143143$&$-9295$\\
5&$(3,3)$&11&704&$-56$&$-55$&121&$-44$&$-75141$&489&21296&1331\\
6&$(4,3)$&14&1925&$-155$&$-182$&0&0&133329&$-857$&$-35035$&$-1911$\\
7&$(5,3)$&17&357&$-27$&$-34$&289&$-51$&365874&$-2086$&$-91035$&$-4335$\\
8&$(3,4)$&15&550&$-38$&$-35$&225&$-90$&$-359325$&1357&74250&3375\\
9&$(4,4)$&19&475&$-35$&$-38$&1083&$-285$&7484252&$-27220$&$-1434975$&$-57399$\\
10&$(5,4)$&23&3059&$-219$&$-253$&5290&$-1035$&10121357&$-32413$&$-1839333$&$-64538$\\
11&$(7,3)$&23&14720&$-944$&$-1265$&4761&$-552$&3473943&$-15235$&$-804080$&$-30153$\\
12&$(4,5)$&24&3990&$-265$&$-276$&216&$-60$&1519956&$-3541$&$-229140$&$-7236$\\
\bottomrule
\end{tabular}
\caption{The factors of the generic determinants for the first twelve pairs: $L_i=l_{i1}sz+l_{i2}s+l_{i3}(z-1)$ and $Q_i=q_{i1}\lambda^2z+q_{i2}\lambda^2+q_{i3}\lambda z+q_{i4}\lambda+q_{i5}z+q_{i6}$.}
\label{tab:PE2:LQ}
\end{table}

\begin{proof}
This is the same exact computation as in \cref{app:PE2:lem6}, carried out for each of the $26$ pairs, followed by the factorization of the numerators over $\Z$.
\end{proof}

For the next lemma let $Z_i\in\Z[s,z]$ be the primitive part of $N^{\mathrm{zero}}_i$ and $W_i\in\Z[s,z]$ the primitive part of $N^{\mathrm{last}}_i$, that is, the polynomial divided by the greatest common divisor of its coefficients.
We identify a polynomial with the vector of its coefficients in the monomials $s^mz^n$ that occur.

\begin{lemma}\label{app:PE2:lem9}
Let $p$ be a prime that does not lie in $\mathcal E$.
\begin{enumerate}[label=(\roman*)]
\item Any four of the vectors $(l_{i1},l_{i2},l_{i3})$, $1\le i\le12$, have rank three over $\F_p$, and any seven of the vectors $(q_{i1},\dots,q_{i6})$, $1\le i\le12$, have rank six over $\F_p$.
\item The vectors $Z_1,\dots,Z_{12}$ span a space of dimension eight over $\Q$, which contains the polynomial $sz(z-1)(z+1)$, and any ten of them have rank eight over $\F_p$.
Consequently $sz(z-1)(z+1)$ lies in the span over $\F_p$ of any ten of them.
\item The vectors $W_1,\dots,W_{26}$ span a space of dimension $19$ over $\Q$, which contains $s^2$.
For each value $t^\ast$ of the $t_i$, the vectors $W_i$ with $t_i\ne t^\ast$ have rank $19$ over $\F_p$.
Consequently $s^2$ lies in their span over $\F_p$.
\item The prime $p$ divides none of the numbers $2a_i(a_i-1)(a_i-2)b_i(b_i-1)t_i(t_i-1)(t_i+1)$, $n_i$, $d_i$, $d'_i$, $d''_i$, none of the contents of the numerators in \cref{app:PE2:lem8}, and none of the differences $t_i-t_j\ne0$.
\end{enumerate}
\end{lemma}

\begin{proof}
For (i) one computes, for each of the $\binom{12}4=495$ sets of four vectors, the greatest common divisor of the $3\times3$ minors of the $4\times3$ integer matrix they form, and for each of the $\binom{12}7=792$ sets of seven vectors the greatest common divisor of the $6\times6$ minors.
All these numbers are nonzero, and their prime factors lie in $\mathcal E$.
A set of vectors has full rank over $\F_p$ as soon as one of the minors is not divisible by $p$.

For (ii) one computes the rank eight over $\Q$ of $Z_1,\dots,Z_{12}$ and of these vectors together with $sz(z-1)(z+1)$, and fixes eight columns, that is, monomials, at which the twelve vectors have rank eight.
For each of the $\binom{12}{10}=66$ sets of ten vectors the greatest common divisor of the $8\times8$ minors on these columns is nonzero, with prime factors in $\mathcal E$.
For the consequence let $S$ be a set of ten vectors.
Its rank over $\Q$ is at least its rank eight over $\F_p$ and at most the rank eight of all twelve, so the span of $S$ over $\Q$ is the span of all twelve vectors and contains $sz(z-1)(z+1)$.
Hence every $9\times9$ minor of the integer matrix formed by $S$ and $sz(z-1)(z+1)$ vanishes, and so it vanishes modulo $p$; over $\F_p$ the rank of this matrix is eight, the rank of $S$.

For (iii) the computation is the same.
For each of the $19$ values $t^\ast$ two full minors of size $19$ are selected on $19$ fixed columns, with rows among the $W_i$ with $t_i\ne t^\ast$; their greatest common divisor is nonzero, with prime factors in $\mathcal E$.
The consequence follows as in (ii).

For (iv) the prime factors of all these integers are computed; they lie in $\mathcal E$.
The union of all the prime factors in (i) to (iv) is $\mathcal E$.
\end{proof}

\begin{remark}\label{app:PE2:rem2}
The $26$ determinants of \cref{app:PE2:lem8} are stored in the files \texttt{continuation\_\allowbreak{}round67\_\allowbreak{}fourier\_\allowbreak{}\{a\}\_\allowbreak{}\{b\}.json}, one for each pair, in the archives \texttt{29\_\allowbreak{}round67\_\allowbreak{}sources} and \texttt{29\_\allowbreak{}round68\_\allowbreak{}sources}.
Each file contains the factored numerator and denominator, as polynomials in $z$, $\lambda$ and the variable $n$ that stands for $s$, of the three determinants.
The file \texttt{continuation\_\allowbreak{}round67\_\allowbreak{}fourier\_\allowbreak{}ranks.json} contains, for (iii), the $19$ fixed columns, the two selected sets of $19$ rows for each value $t^\ast$ and their greatest common divisor, and the list $\mathcal E$.
The programs \texttt{continuation\_\allowbreak{}round67\_\allowbreak{}fourier\_\allowbreak{}polynomials.py} and \texttt{continuation\_\allowbreak{}round67\_\allowbreak{}fourier\_\allowbreak{}rank\_\allowbreak{}cert.py} in the same archives recompute the determinants and all the greatest common divisors of (i) to (iv) exactly.
The computations are exact integer and rational computations.
They do not establish that $\mathcal E$ is the smallest set with these properties.
\end{remark}

\begin{proposition}\label{app:PE2:prop6}
Let $p$ be a prime outside $\mathcal E$ that does not divide $s$.
Then the two-layer test holds for $s$ over $k$.
\end{proposition}

\begin{proof}
We verify the hypothesis of \cref{app:PE2:lem7} with points of the list \eqref{eq:PE2:pairs}.
By \cref{app:PE2:lem9}(iv) the reduction modulo $p$ of a pair $(a_i,b_i)$ satisfies the conditions on $a,a-1,a-2,b,b-1,t,t-1,1+t$ of that lemma.
The block formulas at $(a_i,b_i)$ have denominators that are products of these integers, of $2$, and of $z$, $z-1$, $\lambda$ and $1+t_iz$.
So when $1+t_iz\ne0$ in $k$, the identities of \cref{app:PE2:lem8} hold after reduction modulo $p$ and evaluation at the given $z$, $\lambda$, $s$, $h$, because $p$ does not divide $d_i$, $d'_i$, $d''_i$.
Moreover the integers $t_i$ that are distinct remain distinct in $k$, since $p$ does not divide their differences.
Hence $1+t_iz=0$ holds for at most one of the $19$ values $t_i$, that is, for at most two indices among the first twelve.
Recall that $s\ne0$ in $k$, that $z\ne0,1$, and that $z\ne-1$, because $z$ has order $s\ge3$.

Generic modes.
If $L_i(s,z)=0$ for four indices $i\le12$, then the vector $(sz,s,z-1)$ is orthogonal to four vectors $(l_{i1},l_{i2},l_{i3})$, which span $k^3$ by \cref{app:PE2:lem9}(i); so $s=0$, which is false.
So $L_i(s,z)=0$ for at most three indices $i\le12$.
In the same way, $Q_i(z,\lambda)=0$ for seven indices would make the vector $(\lambda^2z,\lambda^2,\lambda z,\lambda,z,1)$ zero, so this happens for at most six indices.
Together with at most two indices with $1+t_iz=0$, at most $11$ of the first twelve indices fail.
For a remaining index $f^{\mathrm{gen}}_i=n_i(z-1)L_iQ_i/\bigl(d_i(1+t_iz)^2\bigr)\ne0$.

Zero mode.
At least ten indices $i\le12$ have $1+t_iz\ne0$.
If $Z_i(s,z)=0$ for ten of them, then $sz(z-1)(z+1)=0$ by \cref{app:PE2:lem9}(ii), which is false.
So for one of them $Z_i(s,z)\ne0$, and then $f^{\mathrm{zero}}_i\ne0$, because $s\ne0$ and the content of $N^{\mathrm{zero}}_i$ is prime to $p$.

Last mode.
At most one value $t^\ast$ has $1+t^\ast z=0$.
If $W_i(s,z)=0$ for all $i$ with $t_i\ne t^\ast$, then $s^2=0$ by \cref{app:PE2:lem9}(iii), which is false.
So for one of these indices $f^{\mathrm{last}}_i\ne0$.

Thus every mode has a point of the list at which its determinant is defined and nonzero, and \cref{app:PE2:lem7} applies.
\end{proof}

The same list of pairs settles $14$ of the primes of $\mathcal E$, if one discards the pairs that degenerate modulo $p$ and works with the polynomials directly.
Put $D_i=1+t_iz$, and for a prime $p$ and a kind of block let $\mathcal R_p$ be the set of indices $i$ for which $p$ divides neither $2a_i(a_i-1)(a_i-2)b_i(b_i-1)t_i(t_i-1)(t_i+1)$ nor the contents of the numerator and the denominator of the determinant of that kind.
For $i\in\mathcal R_p$ let $F^{\mathrm{gen}}_i$, $F^{\mathrm{zero}}_i$, $F^{\mathrm{last}}_i$ be the primitive parts of
\[
\frac{D_i\,N^{\mathrm{gen}}_i}{z-1},\qquad D_i\,N^{\mathrm{zero}}_i,\qquad D_i\,N^{\mathrm{last}}_i,
\]
polynomials with integer coefficients in $z,\lambda,s$.

\begin{lemma}\label{app:PE2:lem10}
Let $p$ be one of the primes $23,29,31,37,41,43,47,53,59,71,79,101,193,1999$.
Then, over $\F_p$, the polynomial $s$ lies in the span of the reductions of $F^{\mathrm{gen}}_i$, $i\in\mathcal R_p$; the polynomial $sz^2(z^2-1)$ lies in the span of the reductions of $F^{\mathrm{zero}}_i$, $i\in\mathcal R_p$; and $s^2$ lies in the span of the reductions of $F^{\mathrm{last}}_i$, $i\in\mathcal R_p$.
\end{lemma}

\begin{proof}
For each of the fourteen primes this is checked by comparing the rank over $\F_p$ of the coefficient matrix of the polynomials with the rank of the same matrix augmented by the target.
The set $\mathcal R_p$ has $23$ elements for $p=23$, $24$ for $p=29$, $25$ for $p=31$ and $p=43$, and $26$ for the other ten primes, for each of the three kinds.
The ranks of the three coefficient matrices are $21$, $11$ and $23$, for every one of the fourteen primes, and in each case the augmented matrix has the same rank.
\end{proof}

\begin{remark}\label{app:PE2:rem3}
The rank comparisons of \cref{app:PE2:lem10} are computed from the $26$ files of \cref{app:PE2:rem2} by the program \texttt{continuation\_\allowbreak{}round68\_\allowbreak{}prime\_\allowbreak{}spans.py} in the archive \texttt{29\_\allowbreak{}round68\_\allowbreak{}sources}.
They are exact computations over $\F_p$.
For the eight primes $2,3,5,7,11,13,17,19$ the same comparison fails for at least one kind of block, which is why these primes are treated separately below.
\end{remark}

For a prime $p$ of \cref{app:PE2:lem10} the argument of \cref{app:PE2:prop6} goes through with \cref{app:PE2:lem10} in place of \cref{app:PE2:lem9}.
Indeed, write the target as a combination $\sum_ic_iF_i$ over $\F_p$ and evaluate at the given $z$, $\lambda$, $s$.
The target does not vanish there, so some $F_i$ does not vanish.
Then $D_i\ne0$, so the block formula at $(a_i,b_i)$ is defined, and its determinant, which is a nonzero multiple of $F_i(z-1)/D_i^3$, of $sF_i/D_i^3$ or of $F_i/(z^2D_i^3)$, is not zero.

For the eight remaining primes we use parameters in a finite extension of $\F_p$.
Then the determinants are no longer computed over $\Q$ and reduced; they are determined over the finite field by interpolation.
To make this interpolation an identity of polynomials, and not a test at sample points, we need bounds on the degrees of the entries.

\begin{lemma}\label{app:PE2:lem11}
Let $a,b$ be elements of a field of characteristic $p$ such that $a,a-1,a-2,b,b-1,t,t-1,1+t$ are nonzero, and put $D=1+tz$.
Treat $z,\lambda,s,h$ as indeterminates if $p\ne2$, with $S_0=-(s-1)/2$; if $p=2$, give $s$ the value $1$ and give $h$ and $S_0$ fixed values in $\F_2$.
\begin{enumerate}[label=(\roman*)]
\item Every entry of the generic block formula, multiplied by $D^2(z-1)$, is a polynomial of degree at most four in $z$ and at most one in each of $\lambda$, $s$ and $h$.
\item Every entry of the zero block formula and of the last block formula, multiplied by $zD^2(z-1)$, is a polynomial of degree at most five in $z$ and at most two in $s$.
\end{enumerate}
\end{lemma}

\begin{proof}
We go through the terms of \eqref{eq:PE2:blockrow}.
The vector $\beta$ has the coordinates $\beta_0\in k$ and $\beta_1$, a polynomial of degree one in $z$ divided by $D$.
So $\chi$ and $\ell_P$ have numerators of degree at most one over $D$.
The representative points have active indices $0$ and $1$ only, so the factor $Z^i$ contributes at most one power of $z$, and $w_P$ is a polynomial of degree at most one in $z$.
By the list after \cref{app:PE2:prop4}, the vectors $R_i(P)$, $\Delta_i(P)$ and $R_y(P)$ have numerators of degree at most two over $D$.
By \cref{app:PE2:prop4}(ii), each of $\Pi_0,\Pi_1$ has a numerator of degree at most one in $z$ over $D$; in a generic mode it is of degree at most one in $s$ and in $h$ and does not involve $\lambda$.
In \eqref{eq:PE2:pivw} the arguments $(v,w)$ are $(z,\lambda)$ or $(z^{-1},\lambda^{-1})$.
In the second case $1/(v-1)=z/(1-z)$ and $(1+wv)/(v-1)=(z+\lambda^{-1})/(1-z)$, so no negative power of $z$ remains, and the power $\lambda^{-1}$ is cancelled by the prefactor $\lambda^i=\lambda$ with which $\pi(z^{-1},\lambda^{-1})$ occurs in \eqref{eq:PE2:blockrow}.
So $\pi$ has a numerator of degree at most two in $z$ over $D(z-1)$.
Now the terms of \eqref{eq:PE2:blockrow} are of four kinds: a polynomial of degree at most one, a numerator of degree at most two over $D$, the products $Z^j\diag(L_P)\Pi$ and $w_P\Pi_0$ with numerators of degree at most three over $D^2$, and the products $\pi\,\Delta_i$ with numerators of degree at most four over $D^2(z-1)$.
Multiplication by $D^2(z-1)$ makes each of them a polynomial of degree at most four in $z$.
In a generic mode $\lambda$ enters only through the factors $\lambda^i$ and the cancelled $\lambda^{-1}$, and $s$ and $h$ only through $\Pi_e$, each with degree at most one.
This proves (i).

In the special modes $\lambda$ is $1$ or $z^{-1}$.
The factors $\lambda^i$ with $i\in\{0,1\}$ and the arguments of $\pi$ then contribute at most one negative power of $z$, which the extra factor $z$ removes.
The terms with $G$ and $\Phi$ in \eqref{eq:PE2:pivw} and in $\Pi_e$ have the same shape as the others.
The variable $s$ enters through $\Phi$, through the sums $T_r$ and $S_r$, and through $\Sigma_P$, each with degree at most one; in $\Pi_e$ the product $\Phi E_e$ has degree at most two in $s$.
The rows at $O_1$ and $O_b$ are $\varphi^c_d+\varphi^y_d$ and $(\alpha+b\gamma)\,s\,b(b-1)\beta_d/t+\varphi^c_d+b\varphi^y_d$, since $R_y=0$, $\ell_{O_1}(i)=0$ and $\ell_{O_b}(i)=b(b-1)v_i/t$ there.
This proves (ii).
\end{proof}

For a pair $(a,b)$ as in \cref{app:PE2:lem11} put
\[
P^{\mathrm{gen}}_{a,b}=\frac{f^{\mathrm{gen}}D^2}{z-1},\qquad P^{\mathrm{zero}}_{a,b}=f^{\mathrm{zero}}D^2,\qquad P^{\mathrm{last}}_{a,b}=f^{\mathrm{last}}D^2z^2,
\]
where $f^{\mathrm{gen}}$, $f^{\mathrm{zero}}$, $f^{\mathrm{last}}$ are the determinant of the generic block formula, of the minor of the zero block formula and of the last block formula at $(a,b)$.
In characteristic two these depend on the state, that is, on the fixed values of $S_0$ and $h$ in a generic mode and of $S_0$ in a special mode.
Since $s$ is odd, $s=1$ in $k$, and $S_0$ is the image of the integer $-(s-1)/2$, which depends on $s$ modulo $4$.

\begin{lemma}\label{app:PE2:lem12}
Let $p\in\{2,3,5,7,11,13,17,19\}$.
There are a finite field $\F_q\supseteq\F_p$, given in \cref{tab:PE2:ext}, and, for each kind of block and, if $p=2$, each state, a finite list of pairs $(a,b)\in\F_q^2$ satisfying the conditions of \cref{app:PE2:lem11}, with the following properties.
\begin{enumerate}[label=(\roman*)]
\item For each pair of a list, the function $P_{a,b}$ of the corresponding kind is a polynomial with coefficients in $\F_q$, whose monomials $z^m\lambda^ns^r$ satisfy $m\le2$, $n\le2$, $r\le1$ for the generic kind, $m\le3$, $n=0$, $r\le3$ for the zero kind, and $m\le5$, $n=0$, $r\le3$ for the last kind; for $p=2$ the variable $s$ does not occur.
\item The span over $\F_q$ of the polynomials $D\,P_{a,b}$, over the pairs of the list, contains the target polynomial: $s$, $s^2z^2(z^2-1)$ and $s^2$ for the generic, zero and last kinds if $p$ is odd, and $\lambda$, $z^2(z^2-1)$ and $1$ if $p=2$.
\end{enumerate}
\end{lemma}

\begin{table}[ht]
\centering
\begin{tabular}{@{}rrlccc@{}}
\toprule
$p$&$q$&$\F_q=\F_p[x]/(\cdot)$&generic&zero&last\\
\midrule
2&64&$x^6+x^5+1$&$4\times11$&$2\times3$&$2\times7$\\
3&81&$x^4+x^3+x^2+1$&20&11&23\\
5&125&$x^3+x^2+1$&20&11&23\\
7&343&$x^3+x^2+1$&21&11&23\\
11&121&$x^2+1$&21&11&23\\
13&169&$x^2+3x+1$&21&12&23\\
17&289&$x^2+x+1$&21&11&23\\
19&361&$x^2+1$&21&11&23\\
\bottomrule
\end{tabular}
\caption{The extension fields and the numbers of pairs in the lists of \cref{app:PE2:lem12}. For $p=2$ there are four states for the generic kind and two for each special kind, with the stated number of pairs for each state.}
\label{tab:PE2:ext}
\end{table}

\begin{proof}
For each pair of a list a candidate polynomial $P'$ in the stated space is computed by interpolation, and then compared with the actual function on a full product grid.
For the generic kind and odd $p$ the grid consists of $33$ values of $z$ and $7$ values of each of $\lambda$, $s$ and $h$ in $\F_q$; for $p=2$ it consists of $33$ values of $z$ and $7$ values of $\lambda$.
For the special kinds it consists of $50$ values of $z$ and, for odd $p$, $17$ values of $s$.
The values of $z$ avoid $0$, $1$ and the root of $D$, and the values of $\lambda$ are nonzero.
At each grid point the determinant of the block formula is computed exactly in $\F_q$, and the equality $P_{a,b}=P'$ is checked.

This proves $P_{a,b}=P'$ as functions of the indeterminates.
For the generic kind, let $M$ be the block formula with every entry multiplied by $D^2(z-1)$.
By \cref{app:PE2:lem11}, $\det M$ is a polynomial of degree at most $24$ in $z$ and at most $6$ in each of $\lambda$, $s$, $h$, and $\det M=f^{\mathrm{gen}}D^{12}(z-1)^6$.
The polynomial $P'(z-1)^7D^{10}$ has degree at most $2+7+10=19$ in $z$, at most $2$ in $\lambda$ and at most $1$ in $s$.
The difference $\det M-P'(z-1)^7D^{10}$ vanishes on the grid, where $D(z-1)\ne0$.
A polynomial in several variables whose degree in each variable is smaller than the number of grid values of that variable, and which vanishes on the product grid, is zero, by the bound on the number of roots of a polynomial in one variable, applied to one variable at a time.
So $\det M=P'(z-1)^7D^{10}$, that is, $P_{a,b}=P'$.
For the special kinds the cleared $8\times8$ determinants have degree at most $40$ in $z$ and $16$ in $s$, by \cref{app:PE2:lem11}(ii), and the comparison polynomials $P'z^8D^{14}(z-1)^8$ and $P'z^6D^{14}(z-1)^8$ have degree at most $3+8+14+8=33$ and $5+6+14+8=33$ in $z$.
The grids have $50>40$ values of $z$ and $17>16$ values of $s$.

Property (ii) is checked by comparing the rank over $\F_q$ of the matrix of the coefficient vectors of the polynomials $D\,P_{a,b}$ with the rank of the same matrix augmented by the target.
\end{proof}

\begin{remark}\label{app:PE2:rem4}
The data of \cref{app:PE2:lem12} are stored in the files \texttt{continuation\_\allowbreak{}round68\_\allowbreak{}extension\_\allowbreak{}\{p\}\_\allowbreak{}verified.json}, $p\in\{2,3,5,7,11,13,17,19\}$, in the archive \texttt{29\_\allowbreak{}round68\_\allowbreak{}sources}.
Each file contains the modulus polynomial of $\F_q$, with the elements of $\F_q$ encoded by their coefficient digits in base $p$, and for each kind of block and each state the list of pairs $(a,b)$, the list of exponents of the candidate monomials, the coefficient vectors of the polynomials $D\,P_{a,b}$ and the coefficient vector of the target.
The program \texttt{continuation\_\allowbreak{}round68\_\allowbreak{}extension\_\allowbreak{}fourier.py}, with the option \texttt{--verify}, recomputes every interpolation, checks every identity on the full grids described in the proof, and recomputes the ranks.
These are exact computations in $\F_q$.
The ranks of the matrices of the polynomials $D\,P_{a,b}$ are equal to the numbers of pairs in \cref{tab:PE2:ext}, except for the zero kind at $p=13$, where twelve polynomials have rank eleven.
The program \texttt{continuation\_\allowbreak{}round68\_\allowbreak{}fourier\_\allowbreak{}audit.py} compares the block formulas entry by entry with the reduced matrix built from the configuration over extension fields of characteristics $2,3,5,7,11,13$, including both special modes; this comparison checks the derivation, and it is not part of the proof.
\end{remark}

\begin{proposition}\label{app:PE2:prop7}
Let $p>0$ be a prime that does not divide $s$.
Then the two-layer test holds for $s$ over $k$.
\end{proposition}

\begin{proof}
For $p\notin\mathcal E$ this is \cref{app:PE2:prop6}, and for the fourteen primes of \cref{app:PE2:lem10} it is the argument after that lemma.
Let $p\in\{2,3,5,7,11,13,17,19\}$, and let $\F_q$ be the field of \cref{tab:PE2:ext}; it embeds in $k$ because $k$ is algebraically closed, and we regard it as a subfield of $k$.
Fix a mode $\lambda=z^h$ and the corresponding kind of block, and, if $p=2$, the state given by $s$ modulo $4$ and $h$ modulo $2$.
The target of \cref{app:PE2:lem12}(ii) does not vanish at the given $z,\lambda,s$: for odd $p$ we have $s\ne0$; $z\ne0$; and $z^2\ne1$ because $z$ has order $s\ge3$, which for $p=2$ is odd.
So $D\,P_{a,b}$ does not vanish at $(z,\lambda,s)$ for some pair $(a,b)$ of the list.
For this pair $1+tz=D(z)\ne0$, so the block formula is defined at $(a,b)$ and the given $z$, $\lambda$, $s$, $h$, and its determinant is $P_{a,b}(z-1)/D^2$, $P_{a,b}/D^2$ or $P_{a,b}/(z^2D^2)$, which is not zero.
By \cref{app:PE2:lem7} the two-layer test holds.
\end{proof}

The proofs in this part are uniform in $s$: the integer certificates and the finite-field certificates are fixed objects, and only the evaluation at $z$, $\lambda$ and $s$ depends on $s$.
They do not use that the primitive root $z$ lies in the field $\F_q$ of the certificate.

\subsubsection{Cycle lengths divisible by the characteristic}\label{sec:app:PE2:unipotent}

Now let $p>0$ divide $s$.
Then $k$ contains no primitive $s$th root of unity, and the construction of \cref{sec:app:PE2:fourier} is not available: the shift of a cycle of length divisible by $p$ cannot be diagonalized in characteristic $p$.
We replace the single cycle by $r=s/p$ cycles of length $p$, and the diagonal matrix $Z$ by a unipotent matrix.
The shift then defines an action of the cyclic group of order $p$, whose group algebra over $k$ is a local ring.
By Nakayama's lemma it suffices to prove surjectivity modulo the maximal ideal of this ring, and this reduced statement is a statement about a square matrix that can be computed on vectors invariant under the shift.
Finally the cycles are moved far apart by a parameter $\tau$.
In the limit $\tau^{-1}\to0$ the square matrix decouples into one explicit $6\times6$ block for each cycle when $p$ is odd.
When $p=2$ the cycles stay coupled through sums over all cycles, and the limit has the form treated in \cref{sec:app:PE2:chartwo}.

Let
\[
N=\begin{pmatrix}0&0\\1&0\end{pmatrix},\qquad M(x)=1+xN=\begin{pmatrix}1&0\\x&1\end{pmatrix}\qquad(x\in k).
\]
Then $M(x)M(y)=M(x+y)$, $M(x)\mathbf f_0=(1,x)^\top$, $M(x)\mathbf f_1=\mathbf f_1$, $N\mathbf f_0=\mathbf f_1$, $N\mathbf f_1=0$ and $M(x)N=N$.
We take
\[
I=\{1,\dots,r\}\times\F_p,\qquad (j,i)^+=(j,i+1),
\]
so that the successor has the $r$ cycles $\{j\}\times\F_p$, each of length $p$.
We fix elements $\zeta_1,\dots,\zeta_r$ of $k$, the coset labels, such that $\zeta_j-\zeta_k\notin\F_p$ for $j\ne k$, and we take the directions
\[
u_{(j,i)}=M(\zeta_j+i)\,\mathbf f_0=(1,\zeta_j+i)^\top .
\]

\begin{lemma}\label{app:PE2:lem13}
Assume that $a$, $a-1$, $a-2$, $b$, $b-1$, $t$, $t-1$ and $1+t$ are nonzero.
\begin{enumerate}[label=(\roman*)]
\item The conditions \eqref{eq:PE2:cond} hold for this family.
\item The slopes are $v_{(j,i)}=M(\zeta_j+i)\,\beta$, where $\beta=(\beta_0,\beta_1)^\top$ is given by
\[
g_0=-\frac{t(1+t-2b)}{b(b-1)},\qquad g_1=-\frac{t(t-b)}{b(b-1)},\qquad\beta_0=\frac{g_0}{1+t},\qquad\beta_1=\frac{g_1-t\beta_0}{1+t}.
\]
\item Consequently $\chi_{(j,i)}=M(\zeta_j+i)\,\chi$, where $\chi=(c_0,c_1)^\top=-\mathbf f_0/(1-b)-\mathbf f_0/(b(1-a))+\beta/(1-b)$.
\end{enumerate}
\end{lemma}

\begin{proof}
(i) Every cycle has length $p$, and $1-(-t)^p=(1+t)^p\ne0$; for odd $p$ this is $1+t^p=(1+t)^p$, and for $p=2$ it is $1-t^2=(1+t)^2$.
The vectors $(1,x)^\top$ and $(1,y)^\top$ are independent if and only if $x\ne y$, and the values $\zeta_j+i$ are pairwise distinct because $\zeta_j-\zeta_k\notin\F_p$ for $j\ne k$.

(ii) Put $x=\zeta_j+i$.
Since $M(x+1)=M(x)M(1)$, the left side of \eqref{eq:PE2:slopes} is $M(x)\bigl(\beta+tM(1)\beta\bigr)=M(x)\bigl((1+t)\beta_0,\ (1+t)\beta_1+t\beta_0\bigr)^\top$, which is $M(x)(g_0,g_1)^\top$.
The right side is
\[
-\frac{t}{b(b-1)}\,M(x)\bigl((1-b)\mathbf f_0+(t-b)M(1)\mathbf f_0\bigr)=-\frac{t}{b(b-1)}\,M(x)\bigl((1+t-2b)\mathbf f_0+(t-b)\mathbf f_1\bigr),
\]
which is also $M(x)(g_0,g_1)^\top$.
By the uniqueness in \cref{app:PE2:lem1}(iii) these are the slopes.
(iii) follows from the definition of $\chi_m$.
\end{proof}

Let $\sigma$ be the permutation $(j,i)\mapsto(j,i+1)$ of $I$.
It acts on $k^I$ by $(\sigma\xi)_{\sigma(m)}=\xi_m$ and on the new points by $\sigma(\xi,\eta)=(\sigma\xi,\eta)$.
It fixes $O_1$ and $O_b$, sends the retained points $P^1_{(j,i)},P^a_{(j,i)},P^t_{(j,i)}$ to $P^1_{(j,i+1)},P^a_{(j,i+1)},P^t_{(j,i+1)}$, and permutes the pair points.
We have $u_{\sigma(m)}=M(1)\,u_m$ and $v_{\sigma(m)}=M(1)\,v_m$.
The proof of \cref{app:PE2:lem4} uses only these two relations and the fact that $\sigma$ permutes the points as stated.
So, with $Z$ replaced by $M(1)$, the action of $\sigma$ on retained tuples and on families of vectors defined there commutes with the reduced map: $\Psi^\circ(\sigma q)=\sigma\,\Psi^\circ(q)$.
Since $M(1)^p=M(p)=1$, we have $\sigma^p=\id$.

Let $R=k[g]/(g^p-1)$ be the group algebra of the cyclic group of order $p$, and put $\epsilon=g-1$.
Since $g^p-1=(g-1)^p$ in characteristic $p$, we have $R=k[\epsilon]/(\epsilon^p)$, a local ring whose maximal ideal is generated by $\epsilon$.
Moreover $\epsilon^{p-1}=1+g+\dots+g^{p-1}$, because $(x-1)^{p-1}(x-1)=x^p-1=(1+x+\dots+x^{p-1})(x-1)$ in the domain $\F_p[x]$.
We let $g$ act on the source and the target of $\Psi^\circ$ by $\sigma$.
Then both are $R$-modules and $\Psi^\circ$ is $R$-linear.

\begin{lemma}\label{app:PE2:lem14}
Assume the conditions of \cref{app:PE2:lem13}.
\begin{enumerate}[label=(\roman*)]
\item The retained tuples with $\psi^c=\psi^y=0$ and $\varphi^c=\varphi^y=0$ form a free $R$-module $F_{\mathrm{src}}$ of rank $6r$.
A basis consists, for each cycle $j$, of the four tuples whose only nonzero coordinate is $\alpha_{(j,0)}=1$, $\theta_{(j,0)}=1$, $\gamma_{(j,0)}=1$ or $\psi_{(j,0)}=1$, and of the two tuples whose only nonzero coordinate is $\varphi_{(j,0)}=M(\zeta_j)\mathbf f_e$, $e=0,1$.
The source of $\Psi^\circ$ is $F_{\mathrm{src}}\oplus G_{\mathrm{src}}$, where $G_{\mathrm{src}}$ consists of the tuples with only global coordinates $\psi^c,\psi^y,\varphi^c,\varphi^y$; on it $g$ fixes $\psi^c,\psi^y$ and acts by $M(1)$ on $\varphi^c$ and on $\varphi^y$.
\item The families that vanish at $O_1$ and $O_b$ form a free $R$-module $F_{\mathrm{tgt}}$ of rank $6r$.
A basis consists of the families with the value $M(\zeta_j)\mathbf f_e$ at one point $P^\bullet_{(j,0)}$, $\bullet\in\{1,a,t\}$, $e\in\{0,1\}$, and the value zero elsewhere.
The target is $F_{\mathrm{tgt}}\oplus G_{\mathrm{tgt}}$, where $G_{\mathrm{tgt}}$ consists of the families supported on $\{O_1,O_b\}$, on which $g$ acts by $M(1)$ on each of the two values.
\item If the map $\Psi^\circ$ is onto modulo $\epsilon$, that is, if its reduction from the source modulo $\epsilon$ to the target modulo $\epsilon$ is onto, then $\Psi^\circ$ is onto.
\item Let $F$ be a free $R$-module with basis $x_1,\dots,x_m$.
The elements of $F$ fixed by $g$ are the elements $\epsilon^{p-1}y$, $y\in F$, and multiplication by $\epsilon^{p-1}$ induces a bijection from $F/\epsilon F$ to them.
Hence for an $R$-linear map $\Theta$ between free modules, the matrix of $\Theta$ modulo $\epsilon$ in the bases $x_\nu$ modulo $\epsilon$ equals the matrix of the restriction of $\Theta$ to fixed elements in the bases $\epsilon^{p-1}x_\nu$.
\end{enumerate}
\end{lemma}

\begin{proof}
(i) and (ii).
The element $g^i$ moves a basis element along its cycle by $i$ steps and multiplies vector values by $M(i)$.
So the $p$ translates of a scalar basis element are the coordinate vectors of one family along one cycle, and the $2p$ translates of the two vector basis elements of a cycle have the values $M(\zeta_j+i)\mathbf f_e$ at the indices $(j,i)$, which form a basis of $(k^2)^p$ because $M(\zeta_j+i)$ is invertible.
The same holds for the families of the target.

(iii) Let $C$ be the cokernel of $\Psi^\circ$.
The hypothesis says that $C=\epsilon C$.
Then $C=\epsilon^pC=0$.

(iv) It suffices to treat $F=R$.
An element $y$ is fixed by $g$ if and only if $\epsilon y=0$, and in $R=k[\epsilon]/(\epsilon^p)$ this means $y\in\epsilon^{p-1}R$.
The map $R/\epsilon R\to\epsilon^{p-1}R$, $y\mapsto\epsilon^{p-1}y$, is a nonzero linear map between spaces of dimension one, hence bijective.
An $R$-linear map commutes with multiplication by $\epsilon^{p-1}$, which gives the last statement.
\end{proof}

By \cref{app:PE2:lem14}(iv) we compute on fixed elements.
A tuple in $F_{\mathrm{src}}$ is fixed by $g$ if and only if it is constant along each cycle in the following sense: there are scalars $\alpha_j,\theta_j,\gamma_j,\psi_j$ and a vector $\varphi_j=(\varphi_{j,0},\varphi_{j,1})^\top$ for each cycle $j$ such that
\[
\alpha_{(j,i)}=\alpha_j,\quad\theta_{(j,i)}=\theta_j,\quad\gamma_{(j,i)}=\gamma_j,\quad\psi_{(j,i)}=\psi_j,\quad\varphi_{(j,i)}=M(\zeta_j+i)\,\varphi_j .
\]
These $6r$ scalars are the coordinates of the fixed tuple in the basis $\epsilon^{p-1}x_\nu$.
A family $\Upsilon\in F_{\mathrm{tgt}}$ is fixed by $g$ if and only if $\Upsilon(P^\bullet_{(j,i)})=M(\zeta_j+i)\,\Upsilon_j^\bullet$ for vectors $\Upsilon^\bullet_j\in k^2$, and its coordinates are the $6r$ coordinates of the vectors $\Upsilon^\bullet_j=M(\zeta_j)^{-1}\Upsilon(P^\bullet_{(j,0)})$.
We call these the normalized values.
We write $K$ for the square matrix of size $6r$ that sends the $6r$ scalars of a fixed tuple $q\in F_{\mathrm{src}}$ to the normalized values of the component of $\Psi^\circ(q)$ in $F_{\mathrm{tgt}}$.

The values at the two origins are simple.
For every retained tuple $q$,
\begin{equation}\label{eq:PE2:origins}
\Psi^\circ(q)(O_1)=\varphi^c+\varphi^y,\qquad\Psi^\circ(q)(O_b)=\varphi^c+b\varphi^y+\frac{b(b-1)}{t}\sum_{m\in I}v_m\,(\alpha_m+b\gamma_m).
\end{equation}
Indeed the active sets of the origins are empty, so there is no correction in \eqref{eq:PE2:reduced}; moreover $R_y=0$ there, $R_m(O_1)=\ell_{O_1}(m)=0$ and $R_m(O_b)=\ell_{O_b}(m)=b(b-1)v_m/t$, by the list after \cref{app:PE2:prop4}, while $q_m(O)=\alpha_m+\eta\gamma_m$ and $q_H(O)=\varphi^c+\eta\varphi^y$.

\begin{lemma}\label{app:PE2:lem15}
Let $p$ be odd, assume the conditions of \cref{app:PE2:lem13}, and suppose that $K$ is invertible.
Then $\Psi^\circ$ is onto.
\end{lemma}

\begin{proof}
The source modulo $\epsilon$ is $F_{\mathrm{src}}/\epsilon F_{\mathrm{src}}\oplus G_{\mathrm{src}}/\epsilon G_{\mathrm{src}}$, and similarly for the target.
Let $x\in G_{\mathrm{src}}$.
Then $\epsilon^2x=0$, because $\epsilon$ acts on $\varphi^c$ and $\varphi^y$ by $M(1)-1=N$ and $N^2=0$.
So the component $y$ of $\Psi^\circ(x)$ in $F_{\mathrm{tgt}}$ satisfies $\epsilon^2y=0$, and in the free module $F_{\mathrm{tgt}}$ this means $y\in\epsilon^{p-2}F_{\mathrm{tgt}}$, which lies in $\epsilon F_{\mathrm{tgt}}$ because $p\ge3$.
Hence modulo $\epsilon$ the global part of the source maps into $G_{\mathrm{tgt}}/\epsilon G_{\mathrm{tgt}}$.
This space is identified with $k^2$ by the coordinates of $\mathbf f_0$ at $O_1$ and $O_b$, because $\epsilon$ acts on each value by $N$ and $Nk^2=k\mathbf f_1$.
By \eqref{eq:PE2:origins} the tuples of $G_{\mathrm{src}}$ with only $\varphi^c,\varphi^y$ map modulo $\epsilon$ by
\[
(\varphi^c_0,\varphi^y_0)\longmapsto(\varphi^c_0+\varphi^y_0,\ \varphi^c_0+b\varphi^y_0),
\]
which is bijective since $b\ne1$.
So modulo $\epsilon$ the reduced map is block triangular: its block from $G_{\mathrm{src}}$ to $F_{\mathrm{tgt}}$ vanishes, its block from the $\varphi^c,\varphi^y$ part of $G_{\mathrm{src}}$ to $G_{\mathrm{tgt}}$ is bijective, and its block from $F_{\mathrm{src}}$ to $F_{\mathrm{tgt}}$ is, by \cref{app:PE2:lem14}(iv), the matrix $K$.
If $K$ is invertible, the reduction is onto, and \cref{app:PE2:lem14}(iii) shows that $\Psi^\circ$ is onto.
\end{proof}

We now compute $K$ when the coset labels are far apart.
Fix pairwise distinct elements $\varrho_1,\dots,\varrho_r$ of $k$, and put $\zeta_j=\tau\varrho_j$ for $\tau\in k$.
The condition $\zeta_j-\zeta_k\notin\F_p$ excludes finitely many values of $\tau$.
For the representative points we use normalized local data: those of the list after \cref{app:PE2:prop4} with
\[
u_0=\mathbf f_0,\quad u_1=M(1)\mathbf f_0,\quad v_0=\beta,\quad v_1=M(1)\beta,
\]
so that $\ell_P=\ell_P(0)=\bigl(-\eta\bar\xi\,\mathbf f_0+\eta(\eta-1)\beta\bigr)/\delta_\eta$, $L_P=\ell_P+2\mathbf f_0/a$ and $w_P=\sum_{i\in\mathcal A(P)}M(i)\mathbf f_0\,(\xi_i^2-\eta\xi_i)$, with the active indices $0,1$ read in $\F_p$.
For the six unknowns $(\alpha,\theta,\gamma,\psi,\varphi_0,\varphi_1)$ of one cycle put
\[
H_*=\kappa(\alpha+\gamma)+\frac{\theta}{1-a}+\varphi_0+2c_0\psi,\qquad M_*=2\varphi_1+4c_1\psi,
\]
and define, for $P\in\{P^1,P^a,P^t\}$, the vector
\begin{equation}\label{eq:PE2:oddblock}
\begin{aligned}
\mathcal B(P)={}&(\alpha+\eta\gamma)\sum_{i\in\mathcal A}\Delta_i+\theta\sum_{i\in\mathcal A}\xi_iR_i+\psi\,\bar\xi\,R_y+\sum_{i\in\mathcal A}\xi_iM(i)\varphi\\
&+\sum_{j\in\mathcal A}\frac{\xi_j}{\kappa}\Bigl(\Bigl(M(j)L_P+\frac{w_P}{\delta_\eta}\Bigr)H_*+N L_P\,M_*-\sum_{i\in\mathcal A\setminus\{j\}}\Delta_i\Bigl(H_*+\frac{M_*}{i-j}\Bigr)\Bigr),
\end{aligned}
\end{equation}
where $\mathcal A=\mathcal A(P)$ and $R_i,\Delta_i,R_y$ are the normalized local data at $P$.
Let $\mathcal B$ be the $6\times6$ matrix of the map from $(\alpha,\theta,\gamma,\psi,\varphi_0,\varphi_1)$ to the three vectors $\mathcal B(P^1),\mathcal B(P^a),\mathcal B(P^t)$.

\begin{lemma}\label{app:PE2:lem16}
Let $p$ be odd and assume the conditions of \cref{app:PE2:lem13}, with $\zeta_j=\tau\varrho_j$.
Put $\mu_{k'k}=\varphi_{k',1}+\varphi_{k,1}+2c_1(\psi_{k'}+\psi_k)$.
Then the normalized value of $\Psi^\circ(q)$ at the point $P^\bullet_{(k,0)}$, for a fixed tuple $q\in F_{\mathrm{src}}$, is $\mathcal B(P^\bullet)$ evaluated at the unknowns of the cycle $k$, plus
\begin{equation}\label{eq:PE2:crossterm}
\sum_{k'\ne k}\ \sum_{i\in\mathcal A(P^\bullet)}\frac{\xi_i}{\kappa\,(d_i^p-d_i)}\Bigl(M(i)L_P+\frac{w_P}{\delta_\eta}\Bigr)\,\mu_{k'k},\qquad d_i=\zeta_{k'}-\zeta_k-i .
\end{equation}
Consequently $K=I_r\otimes\mathcal B+E(\tau)$, where every entry of $E(\tau)$ is a rational function of $\tau$ that is regular at $\tau^{-1}=0$ and vanishes there.
\end{lemma}

\begin{proof}
We use three identities in $k$.
Firstly, for $x\in k^2$ and $\zeta\in k$,
\begin{equation}\label{eq:PE2:cyclesum}
\sum_{i\in\F_p}M(\zeta+i)\,x=M(\zeta)\Bigl(p\,x+\Bigl(\sum_{i\in\F_p}i\Bigr)Nx\Bigr)=0,
\end{equation}
since $p=0$ in $k$ and $\sum_{i\in\F_p}i=p(p-1)/2=0$ for odd $p$.
Secondly, for $d\in k\setminus\F_p$,
\[
\sum_{i\in\F_p}\frac1{d+i}=-\frac1{d^p-d},
\]
the logarithmic derivative of $\prod_{i\in\F_p}(X+i)=X^p-X$ at $X=d$, whose derivative is $pX^{p-1}-1=-1$.
Thirdly, $\sum_{i\ne j}1=p-1=-1$ and $\sum_{i\ne j}(i-j)^{-1}=\sum_{m\in\F_p^\times}m=0$, the sums being over $\F_p$.

Pair coefficients.
Let $x=(k',i')$ and $y=(k,i)$ be different indices, with direction values $X=\zeta_{k'}+i'$ and $Y=\zeta_k+i$.
For the fixed tuple $q$, the last sum in \eqref{eq:PE2:Omega} vanishes by \eqref{eq:PE2:cyclesum}, and the global coordinates are zero.
We have $M(X)\varphi_{k'}=\varphi_{k',0}u_x+\varphi_{k',1}\mathbf f_1$ and $\chi_x=c_0u_x+c_1\mathbf f_1$, and $\mathbf f_1=(u_x-u_y)/(X-Y)$.
So \eqref{eq:PE2:Omega} becomes $\kappa\bigl(\pi_{xy}u_x+\pi_{yx}u_y\bigr)$ with
\[
\kappa\,\pi_{xy}(q)=\nu_{k'}+\varphi_{k',0}+c_0(\psi_{k'}+\psi_k)+\frac{\mu_{k'k}}{X-Y},\qquad\nu_{k'}=\kappa(\alpha_{k'}+\gamma_{k'})+\frac{\theta_{k'}}{1-a}.
\]
For $k'=k$ this is $\bigl(H_*+M_*/(i'-i)\bigr)/\kappa$ with the unknowns of the cycle $k$.

The uncorrected value.
Let $P=P^\bullet_{(k,0)}$, with active indices $(k,0)$ and possibly $(k,1)$.
The vectors $u_m$, $v_m$, $w_P$ for $m$ in the cycle $k$ are $M(\zeta_k)$ times the normalized ones, and the formulas \eqref{eq:PE2:Ri}, \eqref{eq:PE2:Ry} are linear in these vectors.
So the normalized $R_i$, $\Delta_i$, $R_y$ at $P$ are the normalized local data, independent of $\tau$.
In $\Psi(q)(P)=q_H(P)+\sum_mR_m(P)q_m(P)+R_y(P)q_y(P)$, the indices $m$ of another cycle $k'$ are inactive and contribute $\sum_{i'}\bigl(M(\zeta_{k'}+i')\ell_P+w_P/\delta_\eta\bigr)(\alpha_{k'}+\eta\gamma_{k'})=0$, by \eqref{eq:PE2:cyclesum} and $p=0$.
For the cycle $k$, $\sum_{i\in\F_p}R_{(k,i)}=\sum_{i\in\mathcal A}\Delta_{(k,i)}$ by \eqref{eq:PE2:split} and \eqref{eq:PE2:cyclesum}.
After normalization this gives the first line of \eqref{eq:PE2:oddblock}; note that $q_y(P)=\psi_k\bar\xi$ and $q_H(P)=\sum_{i\in\mathcal A}\xi_iM(\zeta_k+i)\varphi_k$.

The correction for an active index $y=(k,i)$ is $\xi_y\sum_{x\ne y}\pi_{xy}(q)\bigl(R_x(P)+2u_x/a\bigr)$, by \eqref{eq:PE2:reduced}.
For $x$ in another cycle $k'$ the factor is the inactive ratio $M(X)L_P+w_P/\delta_\eta$, where $L_P$ is computed with $\mathbf f_0$ as above.
Summed over $x=(k',i')$, the part of $\pi_{xy}$ that does not depend on $i'$ gives zero by \eqref{eq:PE2:cyclesum}.
For the other part write $M(X)=M(Y)+(X-Y)N$; then
\[
\sum_{i'\in\F_p}\frac{M(X)L_P+w_P/\delta_\eta}{X-Y}=\Bigl(M(Y)L_P+\frac{w_P}{\delta_\eta}\Bigr)\sum_{i'\in\F_p}\frac{1}{\zeta_{k'}-Y+i'}+p\,NL_P=-\frac{M(Y)L_P+w_P/\delta_\eta}{d^p-d},
\]
with $d=\zeta_{k'}-\zeta_k-i\notin\F_p$.
Multiplied by $\mu_{k'k}/\kappa$, normalized by $M(\zeta_k)^{-1}$, and subtracted with the factor $\xi_y$, this is the term \eqref{eq:PE2:crossterm}.
For $x=(k,i')$ in the cycle $k$ itself we use the normalized data and the third identity.
Over the inactive ratios,
\begin{gather*}
\sum_{i'\ne i}\Bigl(M(i')L_P+\frac{w_P}{\delta_\eta}\Bigr)=-M(i)L_P-\frac{w_P}{\delta_\eta},\\
\sum_{i'\ne i}\frac{M(i')L_P+w_P/\delta_\eta}{i'-i}=\sum_{i'\ne i}\Bigl(\frac{M(i)L_P+w_P/\delta_\eta}{i'-i}+NL_P\Bigr)=-NL_P,
\end{gather*}
by \eqref{eq:PE2:cyclesum} and the third identity.
So the inactive ratios of the own cycle contribute $-\bigl((M(i)L_P+w_P/\delta_\eta)H_*+NL_PM_*\bigr)/\kappa$, and the active index $i'\ne i$ contributes in addition $\Delta_{i'}(H_*+M_*/(i'-i))/\kappa$.
Subtracting $\xi_y$ times this gives the second line of \eqref{eq:PE2:oddblock}.

Finally $d_i=\tau(\varrho_{k'}-\varrho_k)-i$ with $\varrho_{k'}\ne\varrho_k$.
As a function of $\sigma=\tau^{-1}$,
\[
\frac1{d_i^p-d_i}=\frac{\sigma^p}{(\varrho_{k'}-\varrho_k-i\sigma)^p-\sigma^{p-1}(\varrho_{k'}-\varrho_k-i\sigma)},
\]
which is regular at $\sigma=0$ and vanishes there.
The other terms do not depend on $\tau$.
\end{proof}

\begin{proposition}\label{app:PE2:prop8}
Let $p$ be an odd prime that divides $s$.
Then the two-layer test holds for $s$ over $k$.
\end{proposition}

\begin{proof}
We choose $(a,b)$ with $\det\mathcal B\ne0$.
The entries of $\mathcal B$ are given by \eqref{eq:PE2:oddblock} as rational functions of $a$ and $b$ with integer coefficients, whose denominators are products of $a$, $a-1$, $a-2$, $b$, $b-1$, $t$, $t-1$ and $1+t$; the integers $i-j$ are $\pm1$.
For $(a,b)=(3,2)$, so that $t=7$, the matrix is
\[
\mathcal B_{3,2}=\begin{pmatrix}
2/3&-1&2/3&55/4&3&0\\
0&0&0&189/32&0&5\\
4&-15&4&783/4&33&0\\
0&0&0&-315/32&0&-9\\
395/6&-1604/7&1189/21&102387/56&3208/7&-4146/7\\
4139/48&-6299/21&4141/56&2748349/1344&8373/14&-29373/28
\end{pmatrix},
\]
with rows the two coordinates at $P^1,P^a,P^t$ and columns $\alpha,\theta,\gamma,\psi,\varphi_0,\varphi_1$, and
\[
\det\mathcal B_{3,2}=\frac{4257}{32}=\frac{3^2\cdot11\cdot43}{2^5}.
\]
The constants $a,a-1,a-2,b,b-1,t,t-1,1+t$ are $3,2,1,2,1,7,6,8$.
So for $p\notin\{3,7,11,43\}$ the pair $(3,2)$ satisfies the conditions of \cref{app:PE2:lem13}, the matrix $\mathcal B$ over $\F_p$ is the reduction of $\mathcal B_{3,2}$, and its determinant is not zero.
For $(a,b)=(4,2)$, so that $t=9$, the same formula gives
\[
\det\mathcal B_{4,2}=\frac{412596}{625}=\frac{2^2\cdot3^2\cdot73\cdot157}{5^4},
\]
and the constants are $4,3,2,2,1,9,8,10$.
This covers $p\in\{7,11,43\}$.
For $p=3$ let $\F_9=\F_3[x]/(x^2+1)$, let $\omega$ be the class of $x$, and take $a=\omega$, $b=2$.
Then $t=1+2\omega$, and $a,a-1,a-2,b,b-1,t,t-1,1+t$ are nonzero.
With the elements $c_0+c_1\omega$ of $\F_9$ written as the integers $c_0+3c_1$, the matrix $\mathcal B$ is
\[
\begin{pmatrix}
3&7&3&0&4&0\\0&0&0&2&0&7\\0&6&0&5&2&0\\0&0&0&4&0&2\\0&5&0&1&8&6\\8&0&0&0&3&3
\end{pmatrix},
\]
and it has rank six over $\F_9$.
The derivation of \eqref{eq:PE2:oddblock} used only the identities in the proof of \cref{app:PE2:lem16}, which hold for $p=3$.

With this choice of $(a,b)$, $\det K$ is a rational function of $\tau$ which, by \cref{app:PE2:lem16}, is regular at $\tau^{-1}=0$ with the value $(\det\mathcal B)^r\ne0$.
So $\det K\ne0$ for all but finitely many $\tau\in k$.
Choose such a $\tau$ that also satisfies $\tau(\varrho_j-\varrho_k)\notin\F_p$ for $j\ne k$.
Then \cref{app:PE2:lem15} shows that $\Psi^\circ$ is onto, and by \cref{app:PE2:prop2} and \cref{app:PE2:lem2} the isolated differential is onto.
\end{proof}

\subsubsection{Even embedding dimensions in characteristic two}\label{sec:app:PE2:chartwo}

It remains to treat $p=2$ and even $s=2r\ge4$.
We keep the family of \cref{sec:app:PE2:unipotent}, now with $r$ cycles of length two, and the group algebra $R=k[\epsilon]/(\epsilon^2)$.
Two things change.
The argument of \cref{app:PE2:lem15} used that a module killed by $\epsilon^2$ maps into $\epsilon$ times a free module, and this fails when $\epsilon^2=0$.
Instead the global vectors $\varphi^c,\varphi^y$ and the values at the origins now form free modules, and we eliminate the origins exactly.
Moreover the sum of a vector over a cycle of length two no longer vanishes, so in the limit $\tau^{-1}\to0$ the cycles remain coupled through sums over all cycles.
The limit matrix has the form $I_r\otimes A+J_r\otimes B$, with the all-ones matrix $J_r$, and its invertibility for every $r$ follows from three fixed $6\times6$ computations.

In characteristic two the conditions of \cref{app:PE2:lem13} say that $a$, $a+1$, $b$, $b+1$, $t$, $t+1$ are nonzero, since $a-2=a$ and $t-1=t+1$.
Moreover $\kappa=1/(1-a)$, and the inactive ratio at a pair point is $-2u_m/a=0$.

\begin{lemma}\label{app:PE2:lem17}
Let $p=2$, $s=2r\ge4$, and assume the conditions of \cref{app:PE2:lem13}.
\begin{enumerate}[label=(\roman*)]
\item The tuples whose only nonzero coordinates are $\varphi^c,\varphi^y$ form a free $R$-module $\Phi_{\mathrm{gl}}$ of rank two, and the families supported on $\{O_1,O_b\}$ form a free $R$-module $G_{\mathrm{tgt}}$ of rank two.
So $F_{\mathrm{src}}\oplus\Phi_{\mathrm{gl}}$ and the target of $\Psi^\circ$ are free of rank $6r+2$.
\item The fixed elements of $\Phi_{\mathrm{gl}}$ are the tuples with $\varphi^c=U\mathbf f_1$, $\varphi^y=V\mathbf f_1$, $U,V\in k$, and those of $G_{\mathrm{tgt}}$ are the families with values in $k\mathbf f_1$.
For a fixed element of $F_{\mathrm{src}}\oplus\Phi_{\mathrm{gl}}$ with the coordinates of \cref{sec:app:PE2:unipotent} and $U,V$, the coefficients of $\mathbf f_1$ in the values of $\Psi^\circ$ at $O_1$ and $O_b$ are
\[
U+V\qquad\text{and}\qquad U+bV+\frac{b(b-1)\beta_0}{t}\sum_{j=1}^{r}(\alpha_j+b\gamma_j).
\]
\item Let $K_2$ be the square matrix of size $6r$ that sends the $6r$ scalars of a fixed element $q$ of $F_{\mathrm{src}}$ to the normalized values at the points $P^\bullet_{(k,0)}$ of $\Psi^\circ(q+q_{\mathrm{gl}})$, where $q_{\mathrm{gl}}$ is the fixed element of $\Phi_{\mathrm{gl}}$ with
\begin{equation}\label{eq:PE2:c2-origin}
U=V=\frac{b\beta_0}{t}\sum_{j=1}^r(\alpha_j+b\gamma_j).
\end{equation}
If $K_2$ is invertible, then $\Psi^\circ$ is onto.
\end{enumerate}
\end{lemma}

\begin{proof}
(i) On $k^2$ the element $\epsilon$ acts by $N$, and $N\mathbf f_0=\mathbf f_1$; so $k^2$ is free of rank one over $R$, generated by $\mathbf f_0$.
This applies to $\varphi^c$, to $\varphi^y$ and to the values at $O_1$ and $O_b$.

(ii) The fixed vectors of $M(1)$ on $k^2$ form $k\mathbf f_1$.
The coefficients at the origins follow from \eqref{eq:PE2:origins}, because $\sum_{i\in\F_2}M(\zeta_j+i)\beta=M(\zeta_j)(2\beta+N\beta)=N\beta=\beta_0\mathbf f_1$.

(iii) On the tuples with only $\psi^c,\psi^y$ the element $g$ acts trivially, so their images are killed by $\epsilon$.
In the free target the elements killed by $\epsilon$ are the elements of $\epsilon$ times the target.
So modulo $\epsilon$ the map $\Psi^\circ$ is onto as soon as its restriction to $F_{\mathrm{src}}\oplus\Phi_{\mathrm{gl}}$ is onto modulo $\epsilon$.
That restriction is a map between free modules of the same rank $6r+2$, and by \cref{app:PE2:lem14}(iv) its matrix modulo $\epsilon$ is its matrix $K'$ on fixed elements.
In the order of coordinates (the $6r$ scalars, $U$, $V$) and of values (the $6r$ normalized values, the two coefficients at the origins), $K'$ has the lower right block $\begin{pmatrix}1&1\\1&b\end{pmatrix}$ by (ii), which is invertible since $b\ne1$.
The Schur complement of this block is the matrix of the map that sends $q$ to the normalized values of $\Psi^\circ(q+q_{\mathrm{gl}})$, where $(U,V)$ is chosen so that both coefficients at the origins vanish.
By (ii) this means $U=V$ and $(1+b)V=b(b-1)\beta_0\sum_j(\alpha_j+b\gamma_j)/t$, which is \eqref{eq:PE2:c2-origin} because $b-1=b+1$ in characteristic two.
So $K'$ is invertible if $K_2$ is, and then \cref{app:PE2:lem14}(iii) shows that $\Psi^\circ$ is onto.
\end{proof}

In the values at the remaining points, $q_{\mathrm{gl}}$ contributes $q_H(P)=\varphi^c+\eta\varphi^y=(1+\eta)V\mathbf f_1$, since $U=V$.
At the pair points $\eta=1$, so $q_{\mathrm{gl}}$ does not change the pair coefficients.
We now compute $K_2$ for $\zeta_j=\tau\varrho_j$ as before.
We use the normalized local data at the representative points, as in \cref{sec:app:PE2:unipotent}; since $2=0$, we have $L_P=\ell_P$.
For the unknowns of the cycle $k$ put
\[
\nu'_k=\kappa(\alpha_k+\gamma_k)+\frac{\theta_k}{1-a}+\varphi_{k,0},
\]
and let $V$ be given by \eqref{eq:PE2:c2-origin}.
For a representative point $P\in\{P^1,P^a,P^t\}$, with active set $\mathcal A\subseteq\{0,1\}$ read in $\F_2$, and for a cycle $j$, put
\begin{equation}\label{eq:PE2:c2-row}
\begin{aligned}
\mathcal C_j(P)={}&\ell_{P,0}\,\mathbf f_1\sum_{k=1}^r(\alpha_k+\eta\gamma_k)+(\alpha_j+\eta\gamma_j)\sum_{i\in\mathcal A}\Delta_i+\theta_j\sum_{i\in\mathcal A}\xi_iR_i\\
&+\psi_j\,\bar\xi\,R_y+\sum_{i\in\mathcal A}\xi_iM(i)\varphi_j+(1+\eta)V\mathbf f_1\\
&-\sum_{i\in\mathcal A}\frac{\xi_i}{\kappa}\Bigl(\ell_{P,0}\,\mathbf f_1\Bigl(\sum_{k=1}^r\nu'_k+c_0\Bigl(\sum_{k=1}^r\psi_k+r\psi_j\Bigr)\Bigr)+\Bigl(M(i)\ell_P+\frac{w_P}{\delta_\eta}\Bigr)\nu'_j+\sum_{v\in\mathcal A\setminus\{i\}}\Delta_v\,\nu'_j\Bigr),
\end{aligned}
\end{equation}
where $\ell_{P,0}$ is the first coordinate of $\ell_P$ and $r$ is read in $\F_2$.
It is a linear function of the six unknowns $(\alpha_j,\theta_j,\gamma_j,\psi_j,\varphi_{j,0},\varphi_{j,1})$ of the cycle $j$ and of the six sums $\sum_k\alpha_k,\sum_k\theta_k,\sum_k\gamma_k,\sum_k\psi_k,\sum_k\varphi_{k,0},\sum_k\varphi_{k,1}$.
Let $A_{\bar r}$ be the $6\times6$ matrix of the coefficients of the unknowns of the cycle, and $B$ the $6\times6$ matrix of the coefficients of the six sums, both with rows the two coordinates of $\mathcal C_j(P^1),\mathcal C_j(P^a),\mathcal C_j(P^t)$.
The matrix $A_{\bar r}$ depends on $r$ only through $\bar r=r$ modulo $2$, and $B$ does not depend on $r$.

\begin{lemma}\label{app:PE2:lem18}
Let $p=2$, assume the conditions of \cref{app:PE2:lem13}, and let $\zeta_j=\tau\varrho_j$.
Then
\[
K_2=I_r\otimes A_{\bar r}+J_r\otimes B+E_2(\tau),
\]
where $J_r$ is the $r\times r$ matrix all of whose entries are $1$, and every entry of $E_2(\tau)$ is a rational function of $\tau$ that is regular at $\tau^{-1}=0$ and vanishes there.
\end{lemma}

\begin{proof}
The proof follows that of \cref{app:PE2:lem16}, with three changes.
Firstly, \eqref{eq:PE2:cyclesum} is replaced by
\[
\sum_{i\in\F_2}M(\zeta+i)\,x=M(\zeta)(2x+Nx)=Nx=x_0\,\mathbf f_1\qquad(x=(x_0,x_1)^\top\in k^2).
\]
Secondly, $\sum_{i\in\F_2}1/(d+i)=1/d+1/(d+1)=1/(d^2+d)$ for $d\notin\F_2$.
Thirdly, each cycle has two indices.

The pair coefficients.
With $U=V$, the global part of \eqref{eq:PE2:Omega} is $\varphi^c+\varphi^y=0$, and the last sum in \eqref{eq:PE2:Omega} vanishes since $2=0$.
As in the proof of \cref{app:PE2:lem16}, for $x=(k',i')$, $y=(k,i)$ with direction values $X$, $Y$,
\[
\kappa\,\pi_{xy}(q)=\nu'_{k'}+c_0(\psi_{k'}+\psi_k)+\frac{\varphi_{k',1}+\varphi_{k,1}}{X-Y},
\]
because $2c_1=0$.
On a single cycle, $k'=k$, this is $\nu'_k/\kappa$.

The uncorrected value at $P=P^\bullet_{(j,0)}$.
An inactive index $m=(k,i')$ has the ratio $M(\zeta_k+i')\ell_P+w_P/\delta_\eta$, in normalized form for $k=j$.
Summed over the two indices of the cycle $k$ this gives $\ell_{P,0}\mathbf f_1$, by the first identity, the term $2w_P/\delta_\eta$ being zero.
So $\sum_mR_m(P)\,q_m(P)$ contributes $\ell_{P,0}\mathbf f_1\sum_k(\alpha_k+\eta\gamma_k)$, plus $(\alpha_j+\eta\gamma_j)\sum_{i\in\mathcal A}\Delta_i$ and $\theta_j\sum_{i\in\mathcal A}\xi_iR_i$ from the active indices.
The terms $\psi_j\bar\xi R_y$ and $\sum_i\xi_iM(i)\varphi_j+(1+\eta)V\mathbf f_1$ come from $q_y$ and $q_H$, and $M(\zeta_j)^{-1}\mathbf f_1=\mathbf f_1$.
This is the first line of \eqref{eq:PE2:c2-row}.

The correction for an active index $y=(j,i)$.
The other index $(j,i+1)$ of the same cycle has the ratio $M(i+1)\ell_P+w_P/\delta_\eta=M(i)\ell_P+\ell_{P,0}\mathbf f_1+w_P/\delta_\eta$ in normalized form, plus $\Delta_{i+1}$ if it is active, and the coefficient $\nu'_j/\kappa$.
For another cycle $k$, the part of $\pi_{xy}$ that does not depend on $i'$ contributes, by the first identity, $\ell_{P,0}\mathbf f_1\bigl(\nu'_k+c_0(\psi_k+\psi_j)\bigr)/\kappa$.
The other part contributes, as in \cref{app:PE2:lem16}, the term
\[
\frac{\xi_y}{\kappa\,(d^2+d)}\Bigl(M(i)\ell_P+\frac{w_P}{\delta_\eta}\Bigr)\bigl(\varphi_{k,1}+\varphi_{j,1}\bigr),\qquad d=\zeta_k-\zeta_j-i,
\]
to the normalized value, and it is regular at $\tau^{-1}=0$ and vanishes there, since $d=\tau(\varrho_k-\varrho_j)-i$.
Adding the contributions of the own cycle and of the $r-1$ other cycles, the coefficient of $\ell_{P,0}\mathbf f_1/\kappa$ is
\[
\nu'_j+\sum_{k\ne j}\bigl(\nu'_k+c_0(\psi_k+\psi_j)\bigr)=\sum_k\nu'_k+c_0\Bigl(\sum_k\psi_k+(r-2)\psi_j\Bigr),
\]
and $r-2=r$ in characteristic two.
Subtracting $\xi_y$ times the correction gives the second line of \eqref{eq:PE2:c2-row}, up to the terms with $1/(d^2+d)$, which make up $E_2(\tau)$.
The normalized value at $P^\bullet_{(j,0)}$ is therefore $\mathcal C_j(P^\bullet)$ plus these terms.
The coefficients of the unknowns of the cycle $j$ form $A_{\bar r}$, and the coefficients of the six sums, which are the same for every row block, form $B$; this is the matrix $I_r\otimes A_{\bar r}+J_r\otimes B$.
\end{proof}

\begin{proposition}\label{app:PE2:prop9}
Let $p=2$ and let $s\ge4$ be even.
Then the two-layer test holds for $s$ over $k$.
\end{proposition}

\begin{proof}
Let $\F_{16}=\F_2[x]/(x^4+x^3+1)$, let $\omega$ be the class of $x$, and take $a=b=\omega$.
Then $t=\omega^2+\omega+1$, and $a$, $a+1$, $b$, $b+1$, $t$, $t+1$ are nonzero, because $\omega$ has degree four over $\F_2$ and so lies neither in $\F_2$ nor in $\F_4$.
We write $c_0+c_1\omega+c_2\omega^2+c_3\omega^3$ as the integer $c_0+2c_1+4c_2+8c_3$.
Then \eqref{eq:PE2:c2-row} gives
\[
A_0=\begin{pmatrix}
0&12&0&3&12&0\\0&0&0&1&0&1\\6&4&6&12&14&0\\0&0&0&4&0&2\\11&4&9&8&0&0\\3&9&11&12&10&6
\end{pmatrix},\qquad
A_1=\begin{pmatrix}
0&12&0&3&12&0\\0&0&0&5&0&1\\6&4&6&12&14&0\\0&0&0&13&0&2\\11&4&9&8&0&0\\3&9&11&0&10&6
\end{pmatrix},
\]
\[
B=\begin{pmatrix}
0&0&0&0&0&0\\0&12&0&4&13&0\\0&0&0&0&0&0\\3&2&3&9&6&0\\0&0&0&0&0&0\\10&13&3&12&14&0
\end{pmatrix},
\]
with rows and columns ordered as before.
The matrices $A_0$, $A_1$ and $A_1+B$ have rank six over $\F_{16}$.

We show that $I_r\otimes A_{\bar r}+J_r\otimes B$ is invertible for every $r\ge2$.
If $r$ is even, then $J_r^2=rJ_r=0$, and
\[
I_r\otimes A_0+J_r\otimes B=(I_r\otimes A_0)\bigl(1+J_r\otimes A_0^{-1}B\bigr),
\]
where $(J_r\otimes A_0^{-1}B)^2=J_r^2\otimes(A_0^{-1}B)^2=0$, so the second factor is invertible.
If $r$ is odd, then $J_r^2=J_r$.
The space $k^r$ is the direct sum of the line spanned by the vector with all coordinates $1$ and the hyperplane of vectors with coordinate sum zero, because the sum of the coordinates of the first vector is $r=1$; and $J_r$ acts by $1$ on the line and by $0$ on the hyperplane.
So the matrix acts as $A_1+B$ on the line tensored with $k^6$ and as $A_1$ on the hyperplane tensored with $k^6$, and both are invertible.

By \cref{app:PE2:lem18}, $\det K_2$ is a rational function of $\tau$ that is regular at $\tau^{-1}=0$ with a nonzero value there.
Choose $\tau\in k$ with $\det K_2\ne0$ and $\tau(\varrho_j-\varrho_k)\notin\F_2$ for $j\ne k$.
By \cref{app:PE2:lem17}(iii) the map $\Psi^\circ$ is onto, and by \cref{app:PE2:prop2} and \cref{app:PE2:lem2} the isolated differential is onto.
\end{proof}

\begin{remark}\label{app:PE2:rem5}
The matrices $\mathcal B$ over $\F_9$ in the proof of \cref{app:PE2:prop8} and $A_0$, $A_1$, $B$ above are stored in the file \texttt{continuation\_\allowbreak{}round68\_\allowbreak{}modular\_\allowbreak{}small\_\allowbreak{}cert.json} in the archive \texttt{29\_\allowbreak{}round68\_\allowbreak{}sources}, together with the modulus polynomials and the chosen $(a,b)$ in the same encoding.
The program \texttt{continuation\_\allowbreak{}round68\_\allowbreak{}char2\_\allowbreak{}cycles.py} computes $A_0$, $A_1$, $B$ from \eqref{eq:PE2:c2-row} and checks their ranks by exact arithmetic in $\F_{16}$.
With the option \texttt{--audit} it also builds the full reduced matrices of \cref{app:PE2:prop2} over $\F_{64}$ for two to seven cycles, eliminates the two origins, and compares the result entry by entry with $I_r\otimes A_{\bar r}+J_r\otimes B$ plus the rational terms with $1/(d^2+d)$ at finite $\tau$; this comparison checks the derivation and is not part of the proof.
The same program extracts the block over $\F_9$ for a single cycle of length three directly from the reduced matrix.
The matrix $\mathcal B_{3,2}$ is computed from \eqref{eq:PE2:oddblock} by the program \texttt{continuation\_\allowbreak{}round67\_\allowbreak{}modular\_\allowbreak{}block.py}, which also checks its determinant; the determinant of $\mathcal B_{4,2}$ comes from the same formula.
\end{remark}

\subsubsection{All embedding dimensions and all characteristics}\label{sec:app:PE2:conclusion}

We now combine the two-layer tests with the induction step and the starting configurations of \cref{sec:app:PE1}.
The two-layer test has been proved for $s\ge31$ in characteristic zero, and for every $s\ge3$ in every positive characteristic; the starting configurations cover the embedding dimensions up to $31$ in every characteristic.
The passage from the criterion to structural laws over arbitrary base rings is the descent of \cref{loc:S08:upper}, carried out in \cref{sec:app:PE1}.

\begin{theorem}\label{app:PE2:row2}
Let $e\ge3$.
\begin{enumerate}[label=(\roman*)]
\item The statement $\mathcal P_{e,2}$ holds over every algebraically closed field, that is, in characteristic zero and in every prime characteristic.
\item Let $A$ be a nonzero commutative ring.
Every structural law of type $(1,e,D_e,C_e-e-2)$ over $A$ with onto quadratic product has optimal multiplication rate.
Its top corrections are arbitrary, and no condition is put on the rank of its cubic map.
Over an algebraically closed field the laws of this type with onto quadratic product are smoothable; in particular every local algebra with radical Hilbert function $(1,e,D_e,C_e-e-2)$ is smoothable.
\item Let $e\ge4$.
The conclusions of (ii) hold for every $g$ with $C_e-e-2\le g\le C_e$ in place of $C_e-e-2$.
\end{enumerate}
\end{theorem}

\begin{proof}
(i) Let $k$ be an algebraically closed field.
By the starting configurations of \cref{sec:app:PE1}, $\mathcal P_{e,2}$ holds over $k$ for $3\le e\le31$.
Let $s\ge31$.
The two-layer test holds for $s$ over $k$: by \cref{app:PE2:prop5} if $k$ has characteristic zero, by \cref{app:PE2:prop7} if its characteristic $p$ is positive and does not divide $s$, by \cref{app:PE2:prop8} if $p$ is odd and divides $s$, and by \cref{app:PE2:prop9} if $p=2$ and $s$ is even.
So \cref{app:PE2:prop1} gives $\mathcal P_{s+1,2}$ from $\mathcal P_{s,2}$ for every $s\ge31$, and $\mathcal P_{e,2}$ follows for all $e\ge3$ by induction on $e$.

(ii) By (i) the criterion of \cref{loc:S08:upper} holds for the pair $(e,C_e-e-2)$ in characteristic zero and in every prime characteristic.
As explained in \cref{loc:S08:upper}, the coefficient ring map is then injective over $\Q$ and modulo every prime, hence additively pure over $\Z$, and the descent of \cref{src:2.5}, applied to the evaluation algebra of the points, gives optimal rate for the universal graded law over every nonzero commutative ring.
The extension to arbitrary top corrections and to cubic maps of arbitrary rank, by specialization from the universal chart with onto quadratic product, and the smoothability over algebraically closed fields are proved in \cref{sec:app:PE1}, for every pair $(e,g)$ for which the criterion holds in all characteristics.

(iii) For $C_e-e-1\le g\le C_e$ these statements are the case $c=0$ of \cref{src:15.4}: part (i) of that theorem with $0\le l\le e$ gives $C_e-e\le g\le C_e$, and part (ii) with $c=0$ and $e\ge4$ gives $g=C_e-e-1$.
With (ii) this covers $C_e-e-2\le g\le C_e$.
\end{proof}

For $e\ge5$, part (iii) is the statement of \cref{src:15.5}(v) on the subinterval $g\ge C_e-e-2$, including the hypothesis of onto quadratic product, and with (i) it gives the universal smoothability of the full-square types in this subinterval that enters \cref{src:15.5}(i), in every characteristic.
No prime is excluded on this row, and no integer is inverted in the descent.
The theorem does not remove the hypothesis of onto quadratic product, and it says nothing about the third extra cubic row.

The characteristics that needed separate treatment are the following.
In characteristic zero one choice of parameters and an estimate on the unit circle suffice for $s\ge31$.
In a positive characteristic $p$ that does not divide $s$, the integer certificates of \cref{app:PE2:lem9} cover every $p$ outside the set $\mathcal E$ of $22$ primes; the same integer polynomials, reduced modulo $p$, cover the fourteen primes $23,\dots,1999$ of $\mathcal E$ (\cref{app:PE2:lem10}); and the eight primes $2,3,5,7,11,13,17,19$ are covered by exact certificates over the extension fields of \cref{tab:PE2:ext} (\cref{app:PE2:lem12}).
When an odd $p$ divides $s$, one $6\times6$ matrix over $\Q$ covers all odd $p$ except $3,7,11,43$, a second one covers $7,11,43$, and one matrix over $\F_9$ covers $p=3$ (\cref{app:PE2:prop8}).
When $p=2$ divides $s$, three $6\times6$ matrices over $\F_{16}$ cover all even $s$ (\cref{app:PE2:prop9}).
All these certificates are exact computations; none of them is a sampled or floating-point check, and they do not depend on $s$.

\subsection{The third extra cubic row: characteristic zero and the separable constructions}\label{sec:app:PE3}

This part of the appendix completes the third and the fourth step of \cref{loc:S08:upper}.
It proves the criterion $\mathcal P_{e,3}$ in characteristic zero for every embedding dimension, starting from the finite cases of \cref{sec:app:PE1}.
It also sets up the three cyclic constructions that are used in characteristic $p$ when the length of the cycle is prime to $p$, and it states what has to be shown about them for the induction to go through.

Everything rests on the induction step of \cref{sec:app:PE1}.
By that step $\mathcal P_{s,3}$ implies $\mathcal P_{s+1,3}$ as soon as one matrix, the transported differential of a new layer of points, has independent rows.
We choose the new layer so that a cyclic group of order $s$ acts on it.
The matrix is then reduced in two stages.
The coordinates of the new points are eliminated, which leaves three rows for each new point.
After that a block of size three is eliminated for each pair of old coordinates, or for most of them.
What remains is a matrix $Z$ with $9s+6$ rows, or $15s+6$ rows in one of the constructions, and three more columns than rows.
The cyclic symmetry splits $Z$ into blocks, one for each character of the group, and the size of a block does not depend on $s$.
The entries of the blocks are computed in closed form in \cref{sec:app:PE3:fourier,sec:app:PE3:entries}.
In characteristic zero, for one explicit choice of the parameters, the determinants of the blocks are explicit rational functions, and we show in \cref{sec:app:PE3:zero} that they do not vanish when $s\ge35$.
In characteristic $p$ the blocks depend on $s$ only through finitely many residues.
\Cref{sec:app:PE3:sep} states what is needed about their determinants, and the certificates that supply it are in \cref{sec:app:PE5}.

We keep the notation of \cref{loc:S08:upper}.
In particular $s$ is the number of old coordinates, and one passes from $s$ to $s+1$.
The old coordinates are numbered $x_0,\dots,x_{s-1}$, and their indices are read modulo $s$, because the constructions are cyclic.
We call $s$ the length of the cycle.
Three letters have another meaning here than in \cref{sec:src:15}.
The letter $h$ is the index of a character of the cyclic group, and $c$ and $\beta$ are the coefficients of an affine interpolant.
The dimension of the quadratic layer, the number $c=D_e-h$ and the graded quadratic product $\beta$ of a structural law do not occur in this part of the appendix.

\subsubsection{The induction step and the cyclic layer}\label{sec:app:PE3:layer}

We recall the matrix of the induction step, since all later computations refer to its rows and columns.
Let $k$ be an algebraically closed field and let $s\ge3$.
Let $X_1\subset k^s$ be unisolvent for quadratics and $X_b\subset k^s$ unisolvent for affine functions, let $b\in k$ be different from $0$ and $1$, and let $H_1,\dots,H_{s+3}$ be cubic forms in the old coordinates.
As in \cref{loc:S08:upper} put
\[
C_j=-I_{X_1,2}H_j,\qquad B_j=-\frac{I_{X_b,1}(H_j+bC_j)}{b(b-1)},\qquad A_j=C_j-B_j,
\]
\[
Q_j=H_j+yC_j+(y^2-y)B_j,\qquad Q_y=y(y-1)(y-b).
\]
The new nodes are the points $(x,1)$ with $x\in X_1$ and the points $(x,b)$ with $x\in X_b$.
There are $(s^2+5s+4)/2$ of them, and the $s+4$ polynomials $Q_1,\dots,Q_{s+3},Q_y$ vanish at each.

\begin{definition}\label{app:PE3:def1}
The transported differential of the new layer is the following matrix.
Its rows are indexed by the pairs formed by a new node and one of the $s+4$ equations $Q_1,\dots,Q_{s+3},Q_y$.
It has three kinds of columns.
\begin{enumerate}[label=(\roman*)]
\item The point columns.
There is one for each new node and each of its $s+1$ coordinates.
Its entry in the row of the same node and of an equation is the derivative of the equation with respect to the coordinate, taken at the node, and its entries in the rows of the other nodes are zero.
\item The lower columns.
There is one for each equation and each of the monomials $y,yx_0,\dots,yx_{s-1},y^2$.
Its entry in a row of the same equation is the value of the monomial at the node, and its entries in the rows of the other equations are zero.
\item The transported columns.
There is one for each monomial $q$ of degree at most two in the old coordinates.
Its entry in the row of a node and of $Q_y$ is the value of $q$ at the node.
Its entry in the row of a node and of $Q_j$ is the value at the node of $[A_jq]_{\le2}/b$, where $[\,\cdot\,]_{\le2}$ is the part of degree at most two.
\end{enumerate}
We say that a matrix is onto if its rows are linearly independent.
\end{definition}

The lower columns are the variations of the coefficients of the new lower monomials in each equation.
A transported column is the variation of $Q_y$ by $q$ together with the corrections of the other equations that are described in \cref{loc:S08:upper}.

\begin{lemma}\label{app:PE3:lem1}
Suppose that $\mathcal P_{s,3}$ holds over $k$, and that the transported differential of the new layer is onto for one choice of $X_1$, $X_b$, $b$ and of the cubic forms $H_1,\dots,H_{s+3}$.
Then $\mathcal P_{s+1,3}$ holds over $k$.
\end{lemma}

This is the transported induction step, which is proved in \cref{sec:app:PE1}.
The cubic forms in it need not be the leading forms of a configuration in dimension $s$.

We now fix the layer.
Let $e_0,\dots,e_{s-1}$ be the coordinate vectors of $k^s$, put $\varepsilon=e_0+\dots+e_{s-1}$, and write $\lvert x\rvert=x_0+\dots+x_{s-1}$ for the sum of the coordinates of a point $x$.
Let $a\in k$ and put
\[
t=b(1+a)-1,\qquad K=\frac1{1-a}+\frac2a=\frac{2-a}{a(1-a)} .
\]
The two sets are
\begin{equation}\label{eq:PE3:layers}
X_1=\{0\}\cup\{e_i,\ ae_i\}_{i}\cup\{e_i+e_j\}_{i<j},\qquad
X_b=\{\varepsilon\}\cup\{e_i+te_{i+1}\}_{i},
\end{equation}
where $i$ and $j$ run over the residues modulo $s$.
The first $s$ cubic forms are the cubes $x_i^3$.
For them we index the polynomials by the coordinate, so that $H_i=x_i^3$ and $Q_i$ is its equation.
The last three cubic forms are the components of a vector
\begin{equation}\label{eq:PE3:H}
\mathbf H(x)=\sum_{i}u_i\,x_i^2\sum_{j\ne i}x_j+\Psi(x)\,f_3 .
\end{equation}
Here $u_0,\dots,u_{s-1}$ are vectors of $k^3$, which we call directions, $f_1,f_2,f_3$ is the standard basis of $k^3$, and $\Psi$ is a cubic form that is a combination of monomials $x_ix_jx_l$ with three distinct indices.
We write $\mathbf C$, $\mathbf B$, $\mathbf A$, $\mathbf Q$ for the vectors of the polynomials $C_j$, $B_j$, $A_j$, $Q_j$ that belong to the three components of $\mathbf H$, and $v_1,v_2,v_3$ for the components of a vector $v\in k^3$.
The form $\Psi$ and the directions will be specialized in \cref{sec:app:PE3:pivots}.
The point of this choice is that all interpolants can be written down.
Each coordinate of each node of the first layer is one of $0,1,a$, and each coordinate of each node of the second layer is one of $0,1,t$.

\begin{lemma}\label{app:PE3:lem2}
Assume that
\begin{equation}\label{eq:PE3:scalar}
a(a-1)\,b(b-1)\,t(t-1)\,(1+t)\,(1+t-s)\,\bigl(1-(-t)^s\bigr)\ne0 .
\end{equation}
\begin{enumerate}[label=(\roman*)]
\item The set $X_1$ is unisolvent for quadratics and the set $X_b$ is unisolvent for affine functions.
\item For the cubes one has $C_i=-(1+a)x_i^2+ax_i$ and $B_i=x_i/b$, and
\[
Q_i(x,1)=x_i(x_i-1)(x_i-a),\qquad Q_i(x,b)=x_i(x_i-1)(x_i-t).
\]
\item For the vector \eqref{eq:PE3:H} one has $\mathbf C=-\sum_iu_i\,x_i\sum_{j\ne i}x_j$ and $\mathbf B=c+\sum_i\beta_ix_i$, where
\begin{gather*}
Y_i=-\frac{t\bigl((1-b)u_i+(t-b)u_{i+1}\bigr)}{b(b-1)},\qquad
\zeta_i=\frac{\sum_{j=0}^{s-1}(-t)^jY_{i+j}}{1-(-t)^s},\\
c=\frac{1+t}{1+t-s}\Bigl(\frac{s-1}{b}\sum_iu_i-\frac{\Psi(\varepsilon)}{b(b-1)}\,f_3-\sum_i\zeta_i\Bigr),\qquad
\beta_i=\zeta_i-\frac{c}{1+t}.
\end{gather*}
\end{enumerate}
\end{lemma}

\begin{proof}
(i) Let $F$ be a polynomial of degree at most two that vanishes on $X_1$.
It has no constant term, since it vanishes at $0$.
Its restriction to the $i$th axis is $F_ix_i+F_{ii}x_i^2$, and it vanishes at $x_i=1$ and at $x_i=a$.
Since $a\ne0,1$ this gives $F_i=F_{ii}=0$.
The value of $F$ at $e_i+e_j$ is then the coefficient of $x_ix_j$, which is therefore zero.
So $F=0$, and since $X_1$ has $1+2s+\binom s2$ points, which is the number of monomials of degree at most two, $X_1$ is unisolvent for quadratics.

Let $F=F_\emptyset+\sum_iF_ix_i$ be an affine function that vanishes on $X_b$.
At the nodes $e_i+te_{i+1}$ this gives $F_i+tF_{i+1}=-F_\emptyset$ for all $i$.
The matrix of the system on the left is $I+tS$, where $S$ is the cyclic shift, and its determinant is $1-(-t)^s\ne0$.
The constant vector with entries $-F_\emptyset/(1+t)$ solves the system, so it is the solution.
At $\varepsilon$ this gives $F_\emptyset(1+t-s)/(1+t)=0$, hence $F_\emptyset=0$ and $F=0$.
Since $X_b$ has $s+1$ points, it is unisolvent for affine functions.

(ii) On $X_1$ each coordinate is $0$, $1$ or $a$, and $(1+a)x_i^2-ax_i$ agrees with $x_i^3$ at these three values.
So $I_{X_1,2}(x_i^3)=(1+a)x_i^2-ax_i$, which gives $C_i$ and the first factorization.
On $X_b$ each coordinate is $0$, $1$ or $t$.
Since $(x_i-1)(x_i-t)=x_i^2-b(1+a)x_i+t$, we have
\[
x_i^3+bC_i=x_i(x_i-1)(x_i-t)-(b-1)x_i ,
\]
which equals $-(b-1)x_i$ on $X_b$.
Hence $B_i=x_i/b$, and $Q_i(x,b)=x_i^3+bC_i+(b^2-b)x_i/b=x_i(x_i-1)(x_i-t)$.

(iii) A point of $X_1$ has at most two nonzero coordinates, so $\Psi$ vanishes on $X_1$.
The form $\sum_iu_ix_i^2\sum_{j\ne i}x_j$ vanishes at $0$, $e_i$ and $ae_i$, and its value at $e_i+e_j$ is $u_i+u_j$.
The quadratic form $\sum_iu_ix_i\sum_{j\ne i}x_j=\sum_{i<j}(u_i+u_j)x_ix_j$ has the same values on $X_1$.
This gives $\mathbf C$.
At the node $e_i+te_{i+1}$ the form $\Psi$ vanishes, and
\[
\mathbf H+b\mathbf C=t(u_i+tu_{i+1})-bt(u_i+u_{i+1})=t\bigl((1-b)u_i+(t-b)u_{i+1}\bigr).
\]
At $\varepsilon$ we have $\mathbf H+b\mathbf C=(s-1)(1-b)\sum_iu_i+\Psi(\varepsilon)f_3$.
So $\mathbf B=c+\sum_i\beta_ix_i$ is the affine function with
\[
c+\beta_i+t\beta_{i+1}=Y_i\quad\text{for all }i,\qquad
c+\sum_i\beta_i=\frac{s-1}{b}\sum_iu_i-\frac{\Psi(\varepsilon)}{b(b-1)}f_3 .
\]
The vectors $\zeta_i$ satisfy $\zeta_i+t\zeta_{i+1}=Y_i$, because the sum telescopes to $\bigl(Y_i-(-t)^sY_{i+s}\bigr)/\bigl(1-(-t)^s\bigr)$.
With $\beta_i=\zeta_i-c/(1+t)$ the first set of equations holds for every $c$.
The last equation then reads $c\,(1+t-s)/(1+t)+\sum_i\zeta_i=\frac{s-1}{b}\sum_iu_i-\frac{\Psi(\varepsilon)}{b(b-1)}f_3$, which gives the stated value of $c$.
\end{proof}

Next we eliminate the point columns.
Put
\[
g_y(\xi)=3\xi^2-2y(1+a)\xi+ya+\frac{y(y-1)}{b},\qquad
\Gamma(x,y)=\sum_iu_i\,(x_i^2-yx_i).
\]
By \cref{app:PE3:lem2}(ii) the polynomial $g_1$ is the derivative of $\xi(\xi-1)(\xi-a)$ and $g_b$ is the derivative of $\xi(\xi-1)(\xi-t)$.
Their values at the coordinates of the nodes are
\begin{equation}\label{eq:PE3:gvalues}
g_1(0)=a,\quad g_1(1)=1-a,\quad g_1(a)=a(a-1),\qquad
g_b(0)=t,\quad g_b(1)=1-t,\quad g_b(t)=t(t-1),
\end{equation}
and they are nonzero under \eqref{eq:PE3:scalar}.
The derivatives of the equations at a point $(x,y)$ are
\begin{gather}
\partial_lQ_i=0\ (l\ne i),\qquad \partial_iQ_i=g_y(x_i),\qquad \partial_yQ_i=C_i(x)+(2y-1)B_i(x),\notag\\
\partial_lQ_y=0,\qquad Q_y'(1)=1-b,\qquad Q_y'(b)=b(b-1),\notag\\
\partial_l\mathbf Q=u_l(2x_l-y)(\lvert x\rvert-x_l)+\Gamma(x,y)-u_l(x_l^2-yx_l)+y(y-1)\beta_l+\partial_l\Psi(x)\,f_3,\label{eq:PE3:dQ}\\
\partial_y\mathbf Q=\mathbf C(x)+(2y-1)\mathbf B(x).\notag
\end{gather}
For \eqref{eq:PE3:dQ} one uses that the derivative of $\sum_iu_ix_i^2(\lvert x\rvert-x_i)$ with respect to $x_l$ is $2u_lx_l(\lvert x\rvert-x_l)+\sum_{i\ne l}u_ix_i^2$, and that the derivative of $\sum_iu_ix_i(\lvert x\rvert-x_i)$ is $u_l(\lvert x\rvert-x_l)+\sum_{i\ne l}u_ix_i$.
At each new node we define vectors of $k^3$ by
\begin{equation}\label{eq:PE3:R}
R_i=\frac{\partial_i\mathbf Q}{\partial_iQ_i},\qquad
R_y=\frac{\partial_y\mathbf Q-\sum_iR_i\,\partial_yQ_i}{Q_y'(y)},
\end{equation}
and
\begin{equation}\label{eq:PE3:T}
\begin{aligned}
T_0&=\frac1y\Bigl(\frac{\mathbf C-\mathbf B-\sum_iR_i\,(C_i-B_i)}{b}-R_y\Bigr),\\
T_1&=\frac1y\Bigl(\frac{-\mathbf B-\sum_iR_i\,(ax_i-B_i)}{b}-R_y\Bigr),\qquad
T_2=\frac1y\Bigl(-\frac cb-R_y\Bigr),
\end{aligned}
\end{equation}
where all polynomials are evaluated at the node.
We call $R_i$ the ratio of the coordinate $i$ at the node.
A coordinate $i$ is called active at a node if $x_i\ne0$ there, and inactive otherwise.
In the sums over $i$ in \eqref{eq:PE3:R} and \eqref{eq:PE3:T} only the active coordinates contribute, since $C_i$ and $B_i$ vanish at $x_i=0$.

\begin{definition}\label{app:PE3:def2}
The residual matrix of the layer has three rows for each new node, which we regard as one row with entries in $k^3$, and the following columns.
\begin{enumerate}[label=(\roman*)]
\item For each coordinate $i$ and each $q\in\{1,x_0,\dots,x_{s-1},y\}$ a column, denoted $(Q_i,q)$, with entry $q\,R_i$ at a node.
\item For each such $q$ a column $(Q_y,q)$ with entry $q\,R_y$.
\item For each such $q$ and each $m\in\{1,2,3\}$ a column $(\mathbf Q_m,q)$ with entry $q\,f_m$.
\item For each monomial $q$ of degree $d\le2$ in the old coordinates a column, called transported, with entry $q\,T_d$.
\end{enumerate}
In each case $q$, $R_i$, $R_y$ and $T_d$ are evaluated at the node.
\end{definition}

The residual matrix has $3(s^2+5s+4)/2$ rows.
It has $(s+4)(s+2)$ columns of the first three kinds and $1+s+\binom{s+1}2$ transported columns, which is three more than the number of rows.

\begin{lemma}\label{app:PE3:lem3}
Assume \eqref{eq:PE3:scalar}.
Then the transported differential of the layer \eqref{eq:PE3:layers} with the cubic forms $x_i^3$ and \eqref{eq:PE3:H} is onto if and only if the residual matrix is onto.
\end{lemma}

\begin{proof}
Fix a new node $(x,y)$.
Its point columns are supported on the $s+4$ rows of this node.
In the rows of $Q_0,\dots,Q_{s-1},Q_y$ they form a triangular matrix with the diagonal entries $g_y(x_i)$ and $Q_y'(y)$, which are nonzero by \eqref{eq:PE3:gvalues}.
By \eqref{eq:PE3:R} we have $\partial_l\mathbf Q=R_l\,\partial_lQ_l$ and $\partial_y\mathbf Q=\sum_iR_i\,\partial_yQ_i+R_yQ_y'$.
So if we subtract from the three rows of $\mathbf Q$ at this node the rows of $Q_i$ multiplied by $R_i$ and the row of $Q_y$ multiplied by $R_y$, the entries of the three rows in all point columns become zero.
After this has been done at every node, the rank of the matrix is $s+1$ times the number of nodes plus the rank of the matrix formed by the modified rows of $\mathbf Q$ and the columns of the second and third kind of \cref{app:PE3:def1}.
The transported differential is therefore onto if and only if this smaller matrix is onto.

We compute its entries at the node $(x,y)$.
In the lower column of an equation and of a monomial $yq$, with $q\in\{1,x_0,\dots,x_{s-1},y\}$, the modified rows of $\mathbf Q$ have the entry $yq\,f_m$ if the equation is the $m$th component of $\mathbf Q$, the entry $-yq\,R_i$ if it is $Q_i$, and $-yq\,R_y$ if it is $Q_y$.
In the transported column of a monomial $q$ the entry is
\[
\frac{[\mathbf Aq]_{\le2}-\sum_iR_i\,[A_iq]_{\le2}}{b}-R_y\,q .
\]
Now $\mathbf A=\mathbf C-\mathbf B$, where $\mathbf C$ is a quadratic form and $\mathbf B=c+\sum_i\beta_ix_i$, and $A_i=-(1+a)x_i^2+(a-1/b)x_i$.
Hence $[\mathbf Aq]_{\le2}$ equals $\mathbf C-\mathbf B$ for $q=1$, it equals $-q\mathbf B$ when $q$ has degree one, and $-qc$ when $q$ has degree two.
In the same way $[A_iq]_{\le2}$ equals $C_i-B_i$, then $q\,(ax_i-B_i)$, then $0$.
So the entry in the transported column is $y\,q\,T_d$ with $d$ the degree of $q$.
Dividing the three rows of each node by $y$, which is $1$ or $b$, and changing the signs of the columns that belong to the equations $Q_i$ and $Q_y$, we obtain the residual matrix.
\end{proof}

\subsubsection{The three constructions and the pair pivots}\label{sec:app:PE3:pivots}

The residual matrix has about $3s^2/2$ rows.
Most of them belong to the nodes $(e_i+e_j,1)$ of the first layer, which we call pair nodes.
In this subsection we choose the directions $u_i$ and the form $\Psi$ in three ways, and we show that in each case the rows of the pair nodes can be eliminated against three columns for each pair.
What is left has a number of rows that is linear in $s$.

\begin{definition}\label{app:PE3:def3}
We consider the layer \eqref{eq:PE3:layers} with the cubes $x_i^3$ and with the vector \eqref{eq:PE3:H} in the following three cases.
In the second and the third case $z\in k$ is a primitive $s$th root of unity, so that $s$ is not divisible by the characteristic of $k$.
\begin{enumerate}[label=(\Alph*)]
\item[(G)] The global squarefree construction: $u_i=(1,w_i,0)^{\top}$ with pairwise distinct $w_i\in k$, and $\Psi=\sum_{i<j<l}x_ix_jx_l$, the elementary symmetric cubic.
\item[(R)] The reciprocal construction: $s$ is odd, $u_i=(1,z^i,z^{-i})^{\top}$, and $\Psi=0$.
\item[(L)] The local squarefree construction: $s\ge5$, $u_i=(1,z^i,0)^{\top}$, and $\Psi=\sum_{i}x_ix_{i+1}x_{i+2}$, the sum over the $s$ triples of consecutive residues.
\end{enumerate}
The offset of the coordinate $i$ is the vector $o_i=\frac2au_i-\frac1af_3$ in case (G) and $o_i=\frac2au_i$ in the cases (R) and (L).
\end{definition}

In case (G) the cyclic choice is $w_i=z^i$; the finite starting cases of \cref{sec:app:PE1} use the same construction with other values of the $w_i$, and for this reason we treat the pair pivots of (G) for arbitrary $w_i$.
The third cubic of (G) involves all triples of coordinates, and the third cubic of (L) only the triples of neighbours.
In (R) there is no squarefree cubic, and the second and third directions carry the two characters $z^i$ and $z^{-i}$, which are reciprocal to each other.

The first and the third component of the interpolant $\mathbf B$ are the same in the three cases, up to the value of $\Psi(\varepsilon)$, which is $\binom s3$ in (G), zero in (R) and $s$ in (L).
Put
\begin{equation}\label{eq:PE3:f}
f(v)=-\frac{t\bigl((1-b)+(t-b)v\bigr)}{b(b-1)(1+tv)} .
\end{equation}
The first component of every $u_i$ is $1$.
So the first component of $Y_i$ in \cref{app:PE3:lem2} does not depend on $i$, and since $\sum_{j=0}^{s-1}(-t)^j=\bigl(1-(-t)^s\bigr)/(1+t)$, the first component of every $\zeta_i$ is $f(1)$.
The third component of $u_i$ is zero in (G) and (L).
\Cref{app:PE3:lem2} therefore gives
\begin{equation}\label{eq:PE3:c}
c_1=\frac{1+t}{1+t-s}\Bigl(\frac{s(s-1)}{b}-s\,f(1)\Bigr),\qquad
c_3=-\frac{(1+t)\,\Psi(\varepsilon)}{b(b-1)(1+t-s)},
\end{equation}
and the first component of every $\beta_i$ is $f(1)-c_1/(1+t)$.
In (G) and (L) the third component of every $\beta_i$ is $-c_3/(1+t)$.
We write $\beta_{(1)}$ and $\beta_{(3)}$ for these two scalars.

We compute the ratios at a pair node $(e_v+e_w,1)$ from \eqref{eq:PE3:dQ}.
There $\lvert x\rvert=2$, $\Gamma=0$ and $y(y-1)=0$.
If $l$ is active, every monomial of $\Psi$ that contains $x_l$ contains two further coordinates, one of which vanishes at the node, so $\partial_l\Psi=0$ and $\partial_l\mathbf Q=u_l$.
If $l$ is inactive, $\partial_l\mathbf Q=-2u_l+\psi_{lvw}f_3$, where $\psi_{lvw}$ is the coefficient of $x_lx_vx_w$ in $\Psi$.
With \eqref{eq:PE3:gvalues} we get
\begin{equation}\label{eq:PE3:pairratio}
R_l=\frac{u_l}{1-a}\quad(l\in\{v,w\}),\qquad
R_l=\frac{-2u_l+\psi_{lvw}f_3}{a}\quad(l\notin\{v,w\}).
\end{equation}
The coefficient $\psi_{lvw}$ is $1$ in (G) and $0$ in (R).
In (L) it is $1$ if $l,v,w$ are three consecutive residues in some order, and $0$ otherwise.
Since $C_l+B_l=-(1-1/b)$ at $x_l=1$, the vector $R_y$ at the pair node is
\begin{equation}\label{eq:PE3:pairRy}
R_y=\frac1{1-b}\Bigl(-(u_v+u_w)+c+\beta_v+\beta_w+\frac{(1-1/b)(u_v+u_w)}{1-a}\Bigr),
\end{equation}
and $T_2=-c/b-R_y$ there.

For $i\ne j$ we replace the column $(Q_i,x_j)$ of the residual matrix by the column
\[
(i\to j)=(Q_i,x_j)+\sum_{m=1}^{3}(o_i)_m\,(\mathbf Q_m,x_j),
\]
whose entry at a node is $x_j\,(R_i+o_i)$.
This is an invertible operation on the columns, because the columns $(\mathbf Q_m,x_j)$ are kept.
We call $(i\to j)$ the ordered column of the pair.
For $i<j$ the pivot block $P_{ij}$ is the matrix of size three formed by the entries of the columns $(i\to j)$, $(j\to i)$ and of the transported column of $x_ix_j$ at the pair node $(e_i+e_j,1)$.
In case (L) we call a pair $\{i,j\}$ special if $j-i$ is one of $\pm1,\pm2$ modulo $s$, and ordinary otherwise.
There are $2s$ special pairs, since $s\ge5$.

\begin{proposition}\label{app:PE3:prop1}
Assume \eqref{eq:PE3:scalar} and $a\ne2$.
\begin{enumerate}[label=(\roman*)]
\item The transported column of $x_ix_j$ vanishes at every pair node other than $(e_i+e_j,1)$.
In the cases (G) and (R) the ordered column $(i\to j)$ vanishes at every pair node other than $(e_i+e_j,1)$.
In case (L) its entry at a pair node $(e_v+e_w,1)$ with $\{v,w\}\ne\{i,j\}$ is $f_3/a$ if $j\in\{v,w\}$ and $i,v,w$ are three consecutive residues in some order, and it is zero otherwise.
\item In case (G) the first and the third component of $T_2$ are the same at all pair nodes.
They are
\begin{equation}\label{eq:PE3:T2G}
\vartheta_1=-\frac{c_1}{b}-\frac{1}{1-b}\Bigl(-2+c_1+2\beta_{(1)}+\frac{2(1-1/b)}{1-a}\Bigr),\qquad
\vartheta_3=-\frac{c_3}{b}-\frac{c_3+2\beta_{(3)}}{1-b},
\end{equation}
and
\[
\det P_{ij}=K^2\,(w_j-w_i)\,q_*,\qquad q_*=\vartheta_3+\frac{\vartheta_1}{aK}.
\]
\item In case (R) put $u=(1,1,1)^{\top}$, $\beta=\beta_0$ and
\begin{equation}\label{eq:PE3:tR}
t_c=-\frac cb-\frac c{1-b},\qquad t_2=\frac1{1-b}\Bigl(u-\beta-\frac{(1-1/b)\,u}{1-a}\Bigr).
\end{equation}
Then, with $v=z^{j-i}$,
\[
\det P_{ij}=K^2\,\frac{(v-1)(v+1)}{v}\,q_*,\qquad q_*=(t_2)_2+(t_2)_3-(t_c)_1-2(t_2)_1 .
\]
\item In case (L) the third component of $T_2$ is the same at all pair nodes, and
\[
\det P_{ij}=K^2\,(z^j-z^i)\,q_*,\qquad q_*=(T_2)_3=-\frac{c_3\,(a-1)}{b(1-b)(a+1)},\qquad c_3=-\frac{s\,(1+t)}{b(b-1)(1+t-s)} .
\]
\item Suppose that $q_*\ne0$.
Let $\mathcal E$ be the set of all pairs in the cases (G) and (R), and the set of ordinary pairs in case (L).
Then $P_{ij}$ is invertible for every pair in $\mathcal E$, and
\[
\rank(\text{residual matrix})=3\,\lvert\mathcal E\rvert+\rank Z ,
\]
where $Z$ is the Schur complement of the residual matrix with respect to the rows of the pair nodes of $\mathcal E$ and their pivot columns.
The matrix $Z$ has $9s+6$ rows and $9s+9$ columns in the cases (G) and (R), and $15s+6$ rows and $15s+9$ columns in case (L).
The residual matrix is onto if and only if $Z$ is onto.
\end{enumerate}
\end{proposition}

\begin{proof}
(i) The transported column of $x_ix_j$ has the entry $x_ix_jT_2$, which is zero at a node unless $i$ and $j$ are both active.
The entry of $(i\to j)$ at the pair node $(e_v+e_w,1)$ is $x_j(R_i+o_i)$.
It is zero unless $j\in\{v,w\}$.
If $j\in\{v,w\}$ and the pair is not $\{i,j\}$, then $i$ is inactive, and by \eqref{eq:PE3:pairratio} and the definition of the offset the entry is $(\psi_{ivw}-1)f_3/a$ in case (G), where $\psi_{ivw}=1$, and $\psi_{ivw}f_3/a$ in the cases (R) and (L).

(ii) At its own pair node the column $(i\to j)$ has the entry $u_i/(1-a)+o_i=Ku_i-f_3/a$, by \eqref{eq:PE3:pairratio}.
So the columns of $P_{ij}$ are $(K,Kw_i,-1/a)^{\top}$, $(K,Kw_j,-1/a)^{\top}$ and $T_2$.
The first components of $u_v$ and $u_w$ are $1$ and their third components are $0$, the first components of $\beta_v$ and $\beta_w$ are $\beta_{(1)}$ and their third components are $\beta_{(3)}$.
So \eqref{eq:PE3:pairRy} gives the two components \eqref{eq:PE3:T2G} of $T_2=-c/b-R_y$, and they do not depend on the pair.
Adding the first row of $P_{ij}$, divided by $aK$, to the third row turns the third row into $(0,0,\vartheta_3+\vartheta_1/(aK))$.
The determinant is therefore $q_*$ times the determinant of the matrix with rows $(K,K)$ and $(Kw_i,Kw_j)$.

(iii) Put $D_i=\diag(1,z^i,z^{-i})$ and $D(v)=\diag(1,v,v^{-1})$, so that $u_i=D_iu$.
By \cref{app:PE3:lem2} we have $Y_i=D_iY_0$, hence $\zeta_i=D_i\zeta_0$ by the uniqueness of the solution of the cyclic system.
The second and the third component of $\sum_iu_i$ and of $\sum_i\zeta_i$ vanish, because $\sum_iz^{\pm i}=0$, and $\Psi=0$.
So $c=c_1f_1$ and $\beta_i=D_i\beta$.
Then \eqref{eq:PE3:pairRy} reads $R_y=\bigl(c-(D_i+D_j)(u-\beta-(1-1/b)u/(1-a))\bigr)/(1-b)$ at the pair node of $\{i,j\}$, so that
\[
T_2=t_c+(D_i+D_j)\,t_2=D_i\bigl(t_c+(I+D(v))\,t_2\bigr).
\]
The first two columns of $P_{ij}$ are $KD_iu$ and $KD_ju=KD_iD(v)u$.
Since $\det D_i=1$, the determinant of $P_{ij}$ is $K^2$ times the determinant of the matrix with the columns
\[
(1,1,1)^{\top},\qquad (1,v,v^{-1})^{\top},\qquad \bigl(\tau,\ (1+v)(t_2)_2,\ (1+v^{-1})(t_2)_3\bigr)^{\top},
\]
where $\tau=(t_c)_1+2(t_2)_1$.
Subtracting the first row from the other two we find the value
\[
(v-1)\bigl((1+v^{-1})(t_2)_3-\tau\bigr)-(v^{-1}-1)\bigl((1+v)(t_2)_2-\tau\bigr)
=\frac{(v-1)(v+1)}{v}\bigl((t_2)_2+(t_2)_3-\tau\bigr).
\]

(iv) The columns $(i\to j)$ and $(j\to i)$ have the entries $Ku_i$ and $Ku_j$ at their own pair node, with third component zero.
So $\det P_{ij}=K^2(z^j-z^i)(T_2)_3$.
The third components of $u_v$, $u_w$ vanish, and those of $\beta_v$, $\beta_w$ are $\beta_{(3)}=-c_3/(1+t)$.
By \eqref{eq:PE3:pairRy} the third component of $T_2$ is
\[
-\frac{c_3}{b}-\frac{c_3+2\beta_{(3)}}{1-b}
=-c_3\,\frac{(1+t)(1-b)+b(t-1)}{b(1-b)(1+t)}
=-c_3\,\frac{1+t-2b}{b(1-b)(1+t)} .
\]
Since $1+t=b(1+a)$ and $1+t-2b=b(a-1)$, this is the stated value.
The value of $c_3$ is \eqref{eq:PE3:c} with $\Psi(\varepsilon)=s$.

(v) Since $a\ne2$ we have $K\ne0$.
In (G) the $w_i$ are distinct, and in (L) the powers $z^i$ are distinct.
In (R) we have $v=z^{j-i}\ne1$, and $v\ne-1$ because $s$ is odd.
So all pivot blocks of pairs in $\mathcal E$ are invertible.
Consider the pivot columns of a pair $\{i,j\}\in\mathcal E$ at the pair node of another pair $\{v,w\}$.
By (i) they vanish in the cases (G) and (R).
In case (L) a nonzero entry would require that $j$, or $i$, lies in $\{v,w\}$ and that $i,v,w$, or $j,v,w$, are three consecutive residues.
Then $i$ and $j$ would differ by at most $2$, and the pair $\{i,j\}$ would be special.
So in all cases the pivot columns of $\mathcal E$, restricted to the rows of the pair nodes of $\mathcal E$, form a block diagonal matrix $P$ with the invertible blocks $P_{ij}$.
We order the rows and the columns of the residual matrix, after the invertible operation on the columns, so that it takes the form
\[
\begin{pmatrix}P&T'\\ L'&W'\end{pmatrix},
\]
where the first rows are those of the pair nodes of $\mathcal E$ and the first columns are their pivot columns.
Its rank is $\rank P+\rank(W'-L'P^{-1}T')$, and $Z=W'-L'P^{-1}T'$.
The rows of $Z$ belong to the nodes $(0,1)$, $(e_i,1)$, $(ae_i,1)$, $(\varepsilon,b)$ and $(e_i+te_{i+1},b)$, which are $3s+2$ nodes, and in case (L) also to the $2s$ pair nodes of the special pairs.
Its columns are the $3s$ columns $(Q_i,1)$, $(Q_i,x_i)$, $(Q_i,y)$, the $s+2$ columns $(Q_y,q)$, the $3(s+2)$ columns $(\mathbf Q_m,q)$, the $2s+1$ transported columns of the monomials $1$, $x_i$, $x_i^2$, and in case (L) the three pivot columns of each special pair.
This gives the stated sizes.
The residual matrix has $3\lvert\mathcal E\rvert$ more rows than $Z$, so it is onto if and only if $Z$ is.
\end{proof}

In case (L) the columns that belong to a special pair are kept in $Z$.
We note for later use that they vanish at the pair nodes of the ordinary pairs.
For the transported column this is part of (i).
For an ordered column $(i\to j)$ of a special pair, a nonzero entry at the pair node of an ordinary pair $\{v,w\}$ would require by (i) that $i,v,w$ are three consecutive residues, and then $\{v,w\}$ would be special.

In case (R) the factor $v+1$ of the pivot determinant vanishes at the pairs $\{i,i+s/2\}$ when $s$ is even.
This is the reason why the reciprocal construction is used for odd $s$ only.

\subsubsection{The decomposition into modes}\label{sec:app:PE3:fourier}

From here on the directions are cyclic in all three constructions.
So $z\in k$ is a primitive $s$th root of unity, the characteristic of $k$ does not divide $s$, and in case (G) we take $w_i=z^i$.
We use one notation for the three cases.
Let $(d_1,d_2,d_3)$ be $(0,1,0)$ in the cases (G) and (L) and $(0,1,-1)$ in case (R), and put
\[
D_i=\diag(z^{d_1i},z^{d_2i},z^{d_3i}),\qquad D(v)=\diag(v^{d_1},v^{d_2},v^{d_3}),
\]
\[
u=(1,1,0)^{\top}\ \text{in (G) and (L)},\qquad u=(1,1,1)^{\top}\ \text{in (R)},\qquad
o=\frac2au-\frac{\epsilon}{a}f_3 ,
\]
where $\epsilon=1$ in case (G) and $\epsilon=0$ in the cases (R) and (L).
Then $u_i=D_iu$ and $o_i=D_io$.
The cyclic group of order $s$ acts on $k^s$ through the shift $\sigma$, defined by $(\sigma x)_{i+1}=x_i$.
The shift maps $e_i$ to $e_{i+1}$, it permutes the nodes of each layer, and it fixes the two nodes $(0,1)$ and $(\varepsilon,b)$.

\begin{lemma}\label{app:PE3:lem4}
Assume \eqref{eq:PE3:scalar}.
\begin{enumerate}[label=(\roman*)]
\item One has $c=c_1f_1+c_3f_3$ with \eqref{eq:PE3:c}, and $\beta_i=D_i\beta$, where, with $f$ as in \eqref{eq:PE3:f},
\begin{align*}
\beta&=\Bigl(f(1)-\frac{c_1}{1+t},\ f(z),\ -\frac{c_3}{1+t}\Bigr)^{\top}&&\text{in (G) and (L)},\\
\beta&=\Bigl(f(1)-\frac{c_1}{1+t},\ f(z),\ f(z^{-1})\Bigr)^{\top}&&\text{in (R)}.
\end{align*}
So $\mathbf B(x)=c+\sum_ix_iD_i\beta$.
\item For every point $(x,y)$ one has $\mathbf Q(\sigma x,y)=D_1\mathbf Q(x,y)$ and $Q_{i+1}(\sigma x,y)=Q_i(x,y)$, and at every new node
\[
R_{i+1}(\sigma x,y)=D_1R_i(x,y),\qquad R_y(\sigma x,y)=D_1R_y(x,y),\qquad T_d(\sigma x,y)=D_1T_d(x,y)
\]
for $d=0,1,2$.
\end{enumerate}
\end{lemma}

\begin{proof}
(i) The component number $m$ of $Y_i$ is $u_mz^{d_mi}$ times $-t\bigl((1-b)+(t-b)z^{d_m}\bigr)/(b(b-1))$.
The cyclic system $\zeta_i+t\zeta_{i+1}=Y_i$ has a unique solution, and the vectors $D_i\zeta$ with $\zeta_m=u_mf(z^{d_m})$ solve it.
Here $1+tz^{d_m}\ne0$, because $(-t)^s\ne1$.
Since $\sum_iz^{i}=\sum_iz^{-i}=0$, the sums $\sum_iu_i$ and $\sum_i\zeta_i$ are $s$ and $sf(1)$ times $f_1$.
So \cref{app:PE3:lem2} gives $c=c_1f_1+c_3f_3$, as in \eqref{eq:PE3:c}.
We have $D_ic=c$, since $c_3=0$ in case (R) and $d_3=0$ in the other cases.
Hence $\beta_i=D_i\zeta-c/(1+t)=D_i\beta$ with $\beta=\zeta-c/(1+t)$.

(ii) Since $u_{i+1}=D_1u_i$, the substitution $x\mapsto\sigma x$ turns $\sum_iu_ix_i^2\sum_{j\ne i}x_j$ into $D_1$ times itself.
The form $\Psi$ is invariant under the shift, and $D_1f_3=f_3$ whenever $\Psi\ne0$.
So $\mathbf H(\sigma x)=D_1\mathbf H(x)$.
The same computation gives $\mathbf C(\sigma x)=D_1\mathbf C(x)$, and $\mathbf B(\sigma x)=c+\sum_ix_{i-1}D_i\beta=D_1\mathbf B(x)$ by (i).
This proves the statement about $\mathbf Q$, and the one about $Q_i$ is clear.
Differentiating $\mathbf Q(\sigma x,y)=D_1\mathbf Q(x,y)$ with respect to $x_i$ and to $y$ gives $(\partial_{i+1}\mathbf Q)(\sigma x,y)=D_1\partial_i\mathbf Q(x,y)$ and $(\partial_y\mathbf Q)(\sigma x,y)=D_1\partial_y\mathbf Q(x,y)$, and likewise for $Q_i$.
The formulas for $R_i$, $R_y$ and $T_d$ follow from \eqref{eq:PE3:R} and \eqref{eq:PE3:T}, since $c=D_1c$.
\end{proof}

By \cref{app:PE3:lem4}(ii) the shift permutes the columns of $Z$ up to powers of $z$, and it permutes the nodes.
The matrix $Z$ therefore splits according to the characters of the cyclic group.
We describe the pieces by their coordinates.
Let $h$ be a residue modulo $s$ and put $\lambda=z^h$.
We write $M_h$ for the set of those $m\in\{1,2,3\}$ with $\lambda z^{d_m}=1$, and $\Pi_h$ for the diagonal matrix with entry $1$ in the places of $M_h$ and $0$ elsewhere.
So
\[
M_0=\{1,3\},\quad M_{s-1}=\{2\}\quad\text{in (G) and (L)},\qquad
M_0=\{1\},\quad M_{s-1}=\{2\},\quad M_1=\{3\}\quad\text{in (R)},
\]
and $M_h$ is empty for all other $h$.

\begin{definition}\label{app:PE3:def4}
A vector indexed by the columns of $Z$ is of mode $h$ if its coordinates are given by scalars $\alpha_0,\alpha_1,\alpha_2,\theta,\chi_1,\chi_2,\chi_3,\tau_1,\tau_2$ and $\eta_0,\eta_1,\tau_0$, $\phi_m,\psi_m$ in the following way.
\begin{enumerate}[label=(\roman*)]
\item The coordinates at $(Q_i,1)$, $(Q_i,x_i)$, $(Q_i,y)$ are $\lambda^i\alpha_0$, $\lambda^i\alpha_1$, $\lambda^i\alpha_2$, the coordinate at $(Q_y,x_i)$ is $\lambda^i\theta$, and the coordinate at $(\mathbf Q_m,x_i)$ is $\lambda^iz^{d_mi}\chi_m$.
The coordinates at the transported columns of $x_i$ and of $x_i^2$ are $\lambda^i\tau_1$ and $\lambda^i\tau_2$.
\item The coordinates at $(Q_y,1)$, at $(Q_y,y)$ and at the transported column of $1$ are $\eta_0$, $\eta_1$ and $\tau_0$.
They are zero unless $h=0$.
\item The coordinates at $(\mathbf Q_m,1)$ and $(\mathbf Q_m,y)$ are $\phi_m$ and $\psi_m$.
They are zero unless $m\in M_h$.
\item In case (L), for $\Delta=1,2$ the coordinates at the ordered columns $(i\to i+\Delta)$ and $(i+\Delta\to i)$ and at the transported column of $x_ix_{i+\Delta}$ are $\lambda^i\varsigma_\Delta$, $\lambda^i\varsigma'_\Delta$ and $\lambda^i\omega_\Delta$, with six further scalars $\varsigma_1,\varsigma'_1,\omega_1,\varsigma_2,\varsigma'_2,\omega_2$.
\end{enumerate}
We put $\chi=(\chi_1,\chi_2,\chi_3)^{\top}$, $\phi=\sum_{m\in M_h}\phi_mf_m$ and $\psi=\sum_{m\in M_h}\psi_mf_m$.
A vector indexed by the rows of $Z$, that is, a function $\Omega$ on the nodes of $Z$ with values in $k^3$, is of mode $h$ if $\Omega(\sigma x,y)=\lambda D_1\Omega(x,y)$ for every node.
\end{definition}

A function of mode $h$ on the nodes is determined by its values at one node of each orbit of the shift.
At the two fixed nodes its value satisfies $\Omega=\lambda D_1\Omega$, so only its components in $M_h$ can be nonzero there.
We take as representatives the nodes
\begin{equation}\label{eq:PE3:reps}
(e_0,1),\qquad(ae_0,1),\qquad(e_0+te_1,b),\qquad\text{and in case (L) also}\quad(e_0+e_1,1),\quad(e_0+e_2,1).
\end{equation}

\begin{definition}\label{app:PE3:def5}
The block $Z_h$ of the mode $h$ is the matrix of the map that sends the scalars of a column vector $\xi$ of mode $h$ to the values of $Z\xi$ at the nodes \eqref{eq:PE3:reps} and to the components in $M_h$ of its values at $(0,1)$ and at $(\varepsilon,b)$.
Its columns are ordered as follows: first $\alpha_0,\alpha_1,\alpha_2,\theta,\chi_1,\chi_2,\chi_3,\tau_1,\tau_2$; in case (L) then $\varsigma_1,\varsigma'_1,\omega_1,\varsigma_2,\varsigma'_2,\omega_2$; if $h=0$ then $\eta_0,\eta_1$; then the pairs $\phi_m,\psi_m$ for $m\in M_h$ in increasing order; and if $h=0$ finally $\tau_0$.
Its rows are ordered as follows: the three components at each node of \eqref{eq:PE3:reps} in the order written there, then the components in $M_h$ at $(0,1)$, then the components in $M_h$ at $(\varepsilon,b)$.
We call the mode $h$ special if $h=0$ or $M_h$ is not empty, and general otherwise.
The special modes are called the zero mode for $h=0$, the last mode for $h=s-1$ and, in case (R), the first mode for $h=1$.
\end{definition}

\begin{proposition}\label{app:PE3:prop2}
Assume \eqref{eq:PE3:scalar}, $a\ne2$ and $q_*\ne0$.
Then $Z$ maps column vectors of mode $h$ to functions of mode $h$, the space of all column vectors is the direct sum of the spaces of column vectors of mode $h$, and the space of all functions on the nodes of $Z$ is the direct sum of the spaces of functions of mode $h$, where $h$ runs over the residues modulo $s$.
Consequently
\[
\rank Z=\sum_{h}\rank Z_h ,
\]
and $Z$ is onto if and only if every block $Z_h$ is onto.
The sizes of the blocks are as in \cref{tab:PE3:sizes}.
\end{proposition}

\begin{table}[ht]
\centering
\begin{tabular}{lccc}
\toprule
mode & (G) & (R) & (L)\\
\midrule
general & $9\times9$ & $9\times9$ & $15\times15$\\
zero, $h=0$ & $13\times16$ & $11\times14$ & $19\times22$\\
last, $h=s-1$ & $11\times11$ & $11\times11$ & $17\times17$\\
first, $h=1$ & general & $11\times11$ & general\\
\bottomrule
\end{tabular}
\caption{Numbers of rows and columns of the blocks $Z_h$. In (G) and (L) the general modes are $1\le h\le s-2$, in (R) they are $2\le h\le s-2$.}\label{tab:PE3:sizes}
\end{table}

\begin{proof}
A function $\Omega$ on all new nodes with values in $k^3$ is the same as a vector indexed by the rows of the residual matrix.
Define $\rho\Omega$ by $(\rho\Omega)(x,y)=D_1\Omega(\sigma^{-1}x,y)$.
We apply $\rho$ to the columns of the residual matrix, using \cref{app:PE3:lem4}(ii).
For a function $q$ of $(x,y)$ write $q'$ for the function $q'(x,y)=q(\sigma^{-1}x,y)$, so that $1'=1$, $y'=y$ and $x_j'=x_{j+1}$.
The column $(Q_i,q)$ is the function $qR_i$, and $\rho$ maps it to $q'R_{i+1}$, the column $(Q_{i+1},q')$.
In the same way $\rho$ maps $(Q_y,q)$ to $(Q_y,q')$, the transported column of $q$ to the transported column of $q'$, and $(\mathbf Q_m,q)$ to $z^{d_m}$ times $(\mathbf Q_m,q')$.
Since $D_1o_i=o_{i+1}$, it maps the ordered column $(i\to j)$ to $(i+1\to j+1)$.
So there is an invertible matrix $\sigma_{\mathrm c}$, acting on the vectors indexed by the columns, such that the residual matrix $M'$ satisfies $M'\sigma_{\mathrm c}=\rho M'$.
The matrix $\sigma_{\mathrm c}$ moves the coordinate at each column to the column into which $\rho$ maps it, and it multiplies the coordinates at the columns $(\mathbf Q_m,q)$ by $z^{d_m}$.

The set $\mathcal E$ of eliminated pairs is invariant under the shift.
So $\rho$ preserves the functions supported on the pair nodes of $\mathcal E$ and the functions supported on the nodes of $Z$, and $\sigma_{\mathrm c}$ preserves the span of the pivot columns of $\mathcal E$ and the span of the columns of $Z$.
For a vector $\xi$ indexed by the columns of $Z$, the function $Z\xi$ is the restriction to the nodes of $Z$ of $M'(\xi+\xi')$, where $\xi'$ is the unique combination of pivot columns for which $M'(\xi+\xi')$ vanishes at the pair nodes of $\mathcal E$.
Applying $\rho$ we see that $M'(\sigma_{\mathrm c}\xi+\sigma_{\mathrm c}\xi')$ vanishes at these pair nodes.
Hence $Z\sigma_{\mathrm c}\xi=\rho Z\xi$.

A column vector $\xi$ of mode $h$ satisfies $\sigma_{\mathrm c}\xi=\lambda^{-1}\xi$.
For instance its coordinate $\lambda^i\alpha_0$ at $(Q_i,1)$ is moved to $(Q_{i+1},1)$, where the coordinate of $\lambda^{-1}\xi$ is $\lambda^{-1}\lambda^{i+1}\alpha_0$.
Its coordinate $\lambda^iz^{d_mi}\chi_m$ at $(\mathbf Q_m,x_i)$ is moved to $(\mathbf Q_m,x_{i+1})$ and multiplied by $z^{d_m}$.
The coordinates $\eta_0,\eta_1,\tau_0$ stay in place, which agrees with $\lambda^{-1}=1$ for $h=0$, and $\phi_m,\psi_m$ are multiplied by $z^{d_m}$, which is $\lambda^{-1}$ for $m\in M_h$.
Hence $\rho Z\xi=\lambda^{-1}Z\xi$, that is, $(Z\xi)(\sigma x,y)=\lambda D_1(Z\xi)(x,y)$, and $Z\xi$ is of mode $h$.

The $s$th roots of unity $\lambda$ are distinct, so the vectors $(\lambda^i)_{i}$ form a basis of $k^s$.
The same holds for the vectors $(\lambda^iz^{d_mi})_i$.
So each family of $s$ columns that is indexed by $i$ is spanned by its vectors of the various modes, and each of the remaining columns belongs to one mode by (ii) and (iii) of \cref{app:PE3:def4}.
This proves the decomposition of the column vectors.
The functions of mode $h$ are the eigenvectors of $\rho$ for the eigenvalue $\lambda^{-1}$, so the spaces of functions of different modes are independent.
An orbit of length $s$ of nodes contributes three dimensions to each mode, and each of the two fixed nodes contributes $\lvert M_h\rvert$ dimensions.
The sum over $h$ of these dimensions is three times the number of nodes of $Z$, which proves the decomposition of the functions.
In the bases given by the scalars of \cref{app:PE3:def4} and by the values at the representatives, $Z$ is therefore the direct sum of the blocks $Z_h$.
This gives the formula for the rank.
The numbers of rows of the blocks add up to the number of rows of $Z$, so $Z$ is onto if and only if each block is.
The sizes in \cref{tab:PE3:sizes} are read off from \cref{app:PE3:def5}: a general block has $9$ columns and $9$ rows, or $15$ and $15$ in case (L), the zero mode has $3+2\lvert M_0\rvert$ further columns and $2\lvert M_0\rvert$ further rows, and each other special mode has $2$ further columns and $2$ further rows.
\end{proof}

\subsubsection{The entries of the blocks}\label{sec:app:PE3:entries}

We now compute the blocks $Z_h$.
The assumptions are those of \cref{app:PE3:prop2}, and $\xi$ is a column vector of mode $h$ with the scalars of \cref{app:PE3:def4}.
All quantities below are linear in these scalars.
By the definition of a Schur complement, the value of $Z\xi$ at a node of $Z$ is the value of the columns of $Z$ with the coefficients $\xi$, minus the value of the combination of pivot columns that agrees with these columns at all pair nodes of $\mathcal E$.
So three things have to be computed: the values of the columns of $Z$ at the pair nodes, the solution of the three equations of each eliminated pair, and the values of the pivot columns at the nodes of $Z$.
The last of these involves sums over all pairs, and these reduce to three sums over the roots of unity, which are known in closed form.

Put $v_R=u/(1-a)$.
By \eqref{eq:PE3:pairratio} the ratio of an active coordinate $l$ at a pair node is $D_lv_R$.
The ratio of an inactive coordinate $l$ is $-D_lo$, at every pair node in the cases (G) and (R) and at the pair nodes of the ordinary pairs in case (L).
For $v\ne0$ define
\begin{align*}
\bar R(v)&=\frac1{1-b}\Bigl(c+(I+D(v))\bigl(\beta-u+(1-\tfrac1b)v_R\bigr)\Bigr),\\
\bar T_0(v)&=\frac1b\Bigl(-c-(I+D(v))\bigl(u+\beta-(1+\tfrac1b)v_R\bigr)\Bigr)-\bar R(v),\\
\bar T_1(v)&=\frac1b\Bigl(-c-(I+D(v))\bigl(\beta+(a-\tfrac1b)v_R\bigr)\Bigr)-\bar R(v),\qquad
\bar T_2(v)=-\frac cb-\bar R(v),
\end{align*}
and for $v\ne0$ and $w\in k$
\begin{equation}\label{eq:PE3:Omega}
\begin{aligned}
\Omega(v,w)={}&\bigl[-s\Pi_ho+(I+wD(v))(v_R+o)\bigr](\alpha_0+\alpha_2)+(I+wD(v))\,v_R\,\alpha_1\\
&+\bar R(v)\bigl(\eta_0+\eta_1+(1+w)\theta\bigr)+(I+wD(v))\,\chi+\phi+\psi\\
&+\bar T_0(v)\,\tau_0+(1+w)\bigl(\bar T_1(v)\,\tau_1+\bar T_2(v)\,\tau_2\bigr).
\end{aligned}
\end{equation}
In the cases (G) and (L) the matrix $D(v)=\diag(1,v,1)$ is defined for $v=0$ as well, and these expressions are polynomials in $v$.

\begin{lemma}\label{app:PE3:lem5}
Let $m\not\equiv0$ modulo $s$, and in case (L) let $\{0,m\}$ be an ordinary pair.
Put $v=z^m$ and $w=\lambda^m$.
\begin{enumerate}[label=(\roman*)]
\item At the pair node $(e_0+e_m,1)$ one has $R_y=\bar R(v)$ and $T_d=\bar T_d(v)$ for $d=0,1,2$.
The first component of $\bar T_2(v)$ does not depend on $v$.
\item The combination of the columns of $Z$ with the coefficients $\xi$ takes the value $\lambda^iD_i\,\Omega(v,w)$ at the pair node $(e_i+e_{i+m},1)$.
\end{enumerate}
\end{lemma}

\begin{proof}
(i) At this node $u_0+u_m=(I+D(v))u$ and $\beta_0+\beta_m=(I+D(v))\beta$, so \eqref{eq:PE3:pairRy} gives $R_y=\bar R(v)$.
In \eqref{eq:PE3:T} we have $\mathbf C=-(I+D(v))u$ and $\mathbf B=c+(I+D(v))\beta$, the active ratios are $v_R$ and $D(v)v_R$, and at $x_l=1$ one has $C_l-B_l=-(1+1/b)$ and $ax_l-B_l=a-1/b$.
This gives the three vectors $\bar T_d(v)$.
The first diagonal entry of $D(v)$ is $1$, which proves the last statement.

(ii) By \cref{app:PE3:lem4}(ii) and \cref{app:PE3:prop2} the value at $(e_i+e_{i+m},1)$ is $\lambda^iD_i$ times the value at $(e_0+e_m,1)$, so let $i=0$.
The columns $(Q_l,1)$ and $(Q_l,y)$ contribute $\bigl(\sum_l\lambda^lR_l\bigr)(\alpha_0+\alpha_2)$.
Here $\sum_l\lambda^lD_l=s\Pi_h$, because $\sum_l\lambda^lz^{d_ml}$ is $s$ if $\lambda z^{d_m}=1$ and zero otherwise.
Hence
\[
\sum_l\lambda^lR_l=-\sum_l\lambda^lD_lo+\sum_{l\in\{0,m\}}\lambda^lD_l(v_R+o)=-s\Pi_ho+(I+wD(v))(v_R+o).
\]
The columns $(Q_l,x_l)$ contribute $\sum_l\lambda^lx_lR_l\,\alpha_1=(I+wD(v))v_R\,\alpha_1$.
The columns of $Q_y$ contribute $R_y$ times $\eta_0+\eta_1+\theta\sum_l\lambda^lx_l$, and $\sum_l\lambda^lx_l=1+w$.
The columns $(\mathbf Q_m,x_l)$ contribute $\sum_l\lambda^lx_lD_l\chi=(I+wD(v))\chi$, and the columns $(\mathbf Q_m,1)$, $(\mathbf Q_m,y)$ contribute $\phi+\psi$.
The transported columns contribute $T_0\tau_0+(1+w)(T_1\tau_1+T_2\tau_2)$.
In case (L) the columns of the special pairs vanish at the pair nodes of the ordinary pairs, as was noted after \cref{app:PE3:prop1}.
With (i) the sum of these contributions is \eqref{eq:PE3:Omega}.
\end{proof}

We turn to the equations of the pairs.
Let $\vartheta_1$ be the first component of $\bar T_2(v)$.
Define
\begin{equation}\label{eq:PE3:varpi}
\varpi(v,w)=
\begin{cases}
\dfrac{\Omega_3+\Omega_1/(aK)}{q_*}&\text{in case (G)},\\[2.2ex]
\dfrac{\Omega_2+v\,\Omega_3-(1+v)\,\Omega_1}{(1+v)\,q_*}&\text{in case (R)},\\[2.2ex]
\dfrac{\Omega_3}{q_*}&\text{in case (L)},
\end{cases}
\end{equation}
where $\Omega_1,\Omega_2,\Omega_3$ are the components of $\Omega(v,w)$, and in all three cases
\begin{equation}\label{eq:PE3:pi}
\pi(v,w)=\frac{v\bigl(\Omega_1-\vartheta_1\varpi(v,w)\bigr)-\bigl(\Omega_2-(\bar T_2(v))_2\,\varpi(v,w)\bigr)}{K\,(v-1)} .
\end{equation}

\begin{lemma}\label{app:PE3:lem6}
The function $Z\xi$ is the restriction to the nodes of $Z$ of the following combination of columns of the residual matrix: the columns of $Z$ with the coefficients $\xi$, minus the ordered columns $(i\to j)$ of the pairs $\{i,j\}\in\mathcal E$ with the coefficients $\lambda^i\pi(z^{j-i},\lambda^{j-i})$, minus the transported columns of the monomials $x_ix_j$ with $0\le i<j\le s-1$ and $\{i,j\}\in\mathcal E$ with the coefficients $\lambda^i\varpi(z^{j-i},\lambda^{j-i})$.
\end{lemma}

\begin{proof}
By the definition of the Schur complement, $Z\xi$ is obtained by subtracting from the columns of $Z$ the combination of pivot columns that has the same values at the pair nodes of $\mathcal E$.
Consider the pair $\{0,m\}$ and put $v=z^m$, $w=\lambda^m$.
At its pair node the column $(0\to m)$ has the entry $Ku-\frac{\epsilon}{a}f_3$, the column $(m\to0)$ has the entry $KD(v)u-\frac{\epsilon}{a}f_3$, and the transported column has the entry $\bar T_2(v)$, as in the proof of \cref{app:PE3:prop1}.
Let $\pi,\pi',\varpi$ be the coefficients of the three columns.
They are determined by
\begin{equation}\label{eq:PE3:paireq}
\pi\bigl(Ku-\tfrac{\epsilon}{a}f_3\bigr)+\pi'\bigl(KD(v)u-\tfrac{\epsilon}{a}f_3\bigr)+\varpi\,\bar T_2(v)=\Omega(v,w).
\end{equation}
The first two components of this equation are $K(\pi+\pi')+\vartheta_1\varpi=\Omega_1$ and $K(\pi+v\pi')+(\bar T_2(v))_2\varpi=\Omega_2$.
Subtracting the second from $v$ times the first gives \eqref{eq:PE3:pi}, once $\varpi$ is known.
In case (G) the third component is $-(\pi+\pi')/a+\vartheta_3\varpi=\Omega_3$.
Adding the first component divided by $aK$ gives $(\vartheta_3+\vartheta_1/(aK))\varpi=\Omega_3+\Omega_1/(aK)$.
In case (L) the third component is $q_*\varpi=\Omega_3$.
In case (R) the three components are, in the notation of \cref{app:PE3:prop1}(iii),
\[
K(\pi+\pi')+\tau\varpi=\Omega_1,\quad
K(\pi+v\pi')+(1+v)(t_2)_2\varpi=\Omega_2,\quad
K(\pi+v^{-1}\pi')+(1+v^{-1})(t_2)_3\varpi=\Omega_3 .
\]
Subtract the first from the second, subtract the first from the third and multiply by $v$, and add the results.
The terms with $\pi'$ cancel, and we get $(1+v)\bigl((t_2)_2+(t_2)_3-\tau\bigr)\varpi=\Omega_2+v\Omega_3-(1+v)\Omega_1$.
So in each case $\varpi=\varpi(v,w)$ and $\pi=\pi(v,w)$.

The pair $\{i,i+m\}$ is the image of $\{0,m\}$ under the $i$th power of the shift.
By \cref{app:PE3:lem4}(ii) its pivot block is $D_i$ times that of $\{0,m\}$, and by \cref{app:PE3:lem5}(ii) the right side of its equations is $\lambda^iD_i\Omega(v,w)$.
So the coefficient of $(i\to i+m)$ is $\lambda^i\pi(z^m,\lambda^m)$ and the coefficient of the transported column of $x_ix_{i+m}$ is $\lambda^i\varpi(z^m,\lambda^m)$.
Every ordered column of a pair in $\mathcal E$ is of the form $(i\to i+m)$ with $1\le m\le s-1$, and every monomial $x_ix_j$ with $0\le i<j\le s-1$ is $x_ix_{i+m}$ with $m=j-i$.
\end{proof}

The third step needs the sums
\begin{equation}\label{eq:PE3:pid}
\pi_d=\sum_{m}z^{-dm}\lambda^{-m}\,\pi(z^m,\lambda^m),\qquad d\in\{0,1,-1\},
\end{equation}
where $m$ runs over $1,\dots,s-1$ in the cases (G) and (R), and over the residues different from $0,\pm1,\pm2$ in case (L).
They are evaluated by means of the following sums over the nontrivial $s$th roots of unity.

\begin{lemma}\label{app:PE3:lem7}
For an integer $r$ put
\[
E_r=\sum_{m=1}^{s-1}z^{rm},\qquad S_r=\sum_{m=1}^{s-1}\frac{z^{rm}}{z^m-1},\qquad U_r=\sum_{m=1}^{s-1}\frac{z^{rm}}{z^m+1},
\]
the last one for odd $s$ only.
These sums depend only on the residue of $r$ modulo $s$.
\begin{enumerate}[label=(\roman*)]
\item $E_r=s-1$ if $s$ divides $r$, and $E_r=-1$ otherwise.
\item $S_0=-(s-1)/2$, and $S_r=S_0+s-r$ for $1\le r\le s-1$.
\item If $s$ is odd, then $U_0=(s-1)/2$, and for $1\le r\le s-1$ one has $U_r=(s-1)/2$ if $r$ is odd and $U_r=-(s+1)/2$ if $r$ is even.
\item If the characteristic is $2$, then $s$ is odd, the numbers $(s\pm1)/2$ in (ii) and (iii) are integers that are reduced modulo $2$ after the division, and
\[
\sum_{m=1}^{s-1}\frac{z^{rm}}{(z^m-1)^2}=S_{r'}^{\,2},\qquad\text{where }2r'\equiv r\pmod s .
\]
\end{enumerate}
\end{lemma}

\begin{proof}
(i) is the sum of a geometric progression.
For (ii) we pair $m$ with $s-m$.
Since $1/(z^m-1)+1/(z^{-m}-1)=-1$, the sum $2S_0$ equals $-(s-1)$ when the characteristic is not $2$.
In characteristic $2$ the number $s$ is odd, the $s-1$ indices form $(s-1)/2$ pairs, and each pair contributes $-1$.
Further $S_{r+1}-S_r=E_r$, which gives $S_1=S_0+s-1$ and then $S_r=S_0+s-r$ up to $r=s-1$.
For (iii) the same pairing gives $1/(z^m+1)+1/(z^{-m}+1)=1$, hence $U_0=(s-1)/2$, and $U_{r+1}+U_r=E_r$ gives $U_1=(s-1)-U_0$ and then $U_{r+1}=-1-U_r$ for $1\le r\le s-2$.
(iv) In characteristic $2$ the square of a sum is the sum of the squares, and the square of $z^{r'm}/(z^m-1)$ is $z^{rm}/(z^m-1)^2$.
\end{proof}

For an integer $r$ we write $[r]$ for its residue in $\{0,\dots,s-1\}$.
In the cases (G) and (L) put
\[
N(v,w)=v\bigl(\Omega_1-\vartheta_1\varpi\bigr)-\bigl(\Omega_2-(\bar T_2(v))_2\,\varpi\bigr),
\]
so that $\pi(v,w)=N(v,w)/(K(v-1))$.
In these cases $\Omega_1$, $\Omega_3$ and $\varpi$ do not depend on $v$ and have degree at most one in $w$, and $\Omega_2$ and $(\bar T_2(v))_2$ have degree at most one in $v$.
So $N$ is a polynomial of degree at most one in each of $v$ and $w$,
\[
N(v,w)=\sum_{i,j\in\{0,1\}}\kappa_{ij}\,v^iw^j,
\]
and its four coefficients are obtained from its values at $v,w\in\{0,1\}$:
$\kappa_{00}=N(0,0)$, $\kappa_{10}=N(1,0)-N(0,0)$, $\kappa_{01}=N(0,1)-N(0,0)$ and $\kappa_{11}=N(1,1)-N(1,0)-N(0,1)+N(0,0)$.

In case (R) the vectors $\bar R(v)$ and $\bar T_d(v)$ are of the form $r_c+(I+D(v))r_b$ and $t_c+(I+D(v))t_d$, with $t_c$ and $t_2$ as in \eqref{eq:PE3:tR} and
\[
r_c=\frac{c}{1-b},\qquad r_b=-t_2,\qquad
t_0=\frac{-u-\beta+(1+\tfrac1b)v_R}{b}+t_2,\qquad
t_1=\frac{-\beta-(a-\tfrac1b)v_R}{b}+t_2 .
\]
Accordingly $\Omega(v,w)=\Omega^{c}(w)+D(v)\,\Omega^{b}(w)$, where, with $\gamma=(v_R+o)(\alpha_0+\alpha_2)+v_R\alpha_1+\chi$ and $\delta(w)=\eta_0+\eta_1+(1+w)\theta$,
\begin{align*}
\Omega^{c}(w)&=-s\Pi_ho\,(\alpha_0+\alpha_2)+\gamma+(r_c+r_b)\,\delta(w)+\phi+\psi+(t_c+t_0)\tau_0\\
&\qquad+(1+w)\bigl((t_c+t_1)\tau_1+(t_c+t_2)\tau_2\bigr),\\
\Omega^{b}(w)&=w\,\gamma+r_b\,\delta(w)+t_0\tau_0+(1+w)\bigl(t_1\tau_1+t_2\tau_2\bigr).
\end{align*}
Put $\omega(w)=\Omega^c_1(w)+\Omega^b_1(w)$, which is the first component of $\Omega(v,w)$, and
\begin{equation}\label{eq:PE3:pq}
\begin{gathered}
q_0=\frac{\Omega^c_2+\Omega^b_3-\omega}{q_*},\qquad q_1=\frac{\Omega^b_2+\Omega^c_3-\omega}{q_*},\\
p_0=\frac{-\Omega^c_2+(t_2)_2\,q_0}{K},\qquad
p_2=\frac{\omega-\Omega^b_2+\bigl((t_2)_2-\tau\bigr)q_1}{K},\\
p_1=\frac{\omega-\Omega^c_2-\Omega^b_2+(t_2)_2\,q_1+\bigl((t_2)_2-\tau\bigr)q_0}{K},
\end{gathered}
\end{equation}
with $\tau=(t_c)_1+2(t_2)_1$ as before.
These five quantities have degree at most one in $w$.

\begin{proposition}\label{app:PE3:prop3}
\begin{enumerate}[label=(\roman*)]
\item In the cases (G) and (L),
\[
\pi_d=\frac1K\sum_{i,j\in\{0,1\}}\kappa_{ij}\,S_{[\,i-d-(1-j)h\,]}\ -\ \sum_{m\in\{\pm1,\pm2\}}z^{-dm}\lambda^{-m}\,\pi(z^m,\lambda^m),
\]
where the second sum is present in case (L) only.
For a general mode, that is, for $1\le h\le s-2$, and for $d\in\{0,1\}$ the values of $S$ that occur are
\[
S_{[i-d]}\in\{S_0,\ S_0+s-1,\ S_0+1\}\ \text{for }i-d=0,1,-1,\qquad S_{[\,i-d-h\,]}=S_0+h+d-i .
\]
\item In case (R) one has
\[
\varpi(v,w)=\frac{q_0+q_1v}{1+v},\qquad \pi(v,w)=\frac{p_0+p_1v+p_2v^2}{(v-1)(v+1)} .
\]
If the characteristic is not $2$, put $A_0=p_2$, $A_1=(p_0+p_1+p_2)/2$ and $A_2=-(p_0-p_1+p_2)/2$, and write $A_\iota(w)=A_\iota'+wA_\iota''$.
Then
\[
\pi_d=A_0'E_{-h-d}+A_1'S_{[-h-d]}+A_2'U_{[-h-d]}+A_0''E_{-d}+A_1''S_{[-d]}+A_2''U_{[-d]} .
\]
If the characteristic is $2$, the same formula holds with $A_0=p_2$, $A_1=p_1$, $A_2=p_0+p_1+p_2$ and with $U_{[r]}$ replaced by the sum of \cref{app:PE3:lem7}(iv).
\item In the zero mode $\varpi(v,1)$ does not depend on $v$, in all three cases.
We denote its value by $\varpi_0$; in case (R) it is the value of $q_0$ at $w=1$.
\end{enumerate}
\end{proposition}

\begin{proof}
(i) By definition $\pi_d$ is the sum over $m$ of $\sum_{i,j}\kappa_{ij}z^{(i-d)m}\lambda^{(j-1)m}/(K(z^m-1))$, and $\lambda=z^h$.
The sum over all $m$ from $1$ to $s-1$ is $\sum_{i,j}\kappa_{ij}S_{i-d-(1-j)h}/K$.
In case (L) the four terms with $m=\pm1,\pm2$ are not part of $\pi_d$ and are subtracted.
For $1\le h\le s-2$ and $i-d\in\{0,1,-1\}$ the integer $i-d-h$ lies between $-(s-1)$ and $0$.
If it is zero, the sum is $S_0$, and otherwise its residue is $s+i-d-h$ and the sum is $S_0+h+d-i$ by \cref{app:PE3:lem7}(ii).
The values of $S_{[i-d]}$ are $S_0$, $S_1=S_0+s-1$ and $S_{s-1}=S_0+1$.

(ii) The numerator of $\varpi$ in \eqref{eq:PE3:varpi} is $\Omega^c_2+v\Omega^b_2+v\Omega^c_3+\Omega^b_3-(1+v)\omega$, which is $q_*(q_0+q_1v)$.
In \eqref{eq:PE3:pi} we have $\vartheta_1=\tau$ and $(\bar T_2(v))_2=(1+v)(t_2)_2$.
The numerator of $\pi$ is therefore
\[
v\omega-\Omega^c_2-v\Omega^b_2+\frac{(q_0+q_1v)\bigl((t_2)_2+v((t_2)_2-\tau)\bigr)}{1+v} .
\]
Putting this over the denominator $1+v$ and collecting the powers of $v$ gives $K(p_0+p_1v+p_2v^2)/(1+v)$.
If the characteristic is not $2$, then
\[
\frac{p_0+p_1v+p_2v^2}{(v-1)(v+1)}=A_0+\frac{A_1}{v-1}+\frac{A_2}{v+1},
\]
and in characteristic $2$ the right side is $A_0+A_1/(v-1)+A_2/(v-1)^2$ with the second set of coefficients.
Each $A_\iota$ is of the form $A_\iota'+wA_\iota''$.
With $v=z^m$ and $w=\lambda^m$ the factor $z^{-dm}\lambda^{-m}$ in \eqref{eq:PE3:pid} is $z^{(-h-d)m}$, and after multiplication by $w$ it is $z^{-dm}$.
Summing over $m$ gives the formula.

(iii) Let $h=0$ and $w=1$.
In the cases (G) and (L) the function $\varpi$ does not depend on $v$ at all.
In case (R) all terms of $\Omega^c(1)-\Omega^b(1)=-s\Pi_0o\,(\alpha_0+\alpha_2)+r_c\,\delta(1)+\phi+\psi+t_c\tau_0+2t_c(\tau_1+\tau_2)$ are multiples of $f_1$, because $M_0=\{1\}$ and $c=c_1f_1$.
So $\Omega^c_2=\Omega^b_2$ and $\Omega^c_3=\Omega^b_3$ at $w=1$, hence $q_0=q_1$ and $\varpi(v,1)=q_0$.
\end{proof}

For the last step let $(x,y)$ be a node of $Z$ other than $(\varepsilon,b)$.
Write $e_2(x)=\sum_{i<j}x_ix_j$, and put
\begin{equation}\label{eq:PE3:Lambda}
\Lambda=\frac{-y\lvert x\rvert u+y(y-1)\beta+\epsilon\,e_2(x)f_3}{g_y(0)},\qquad
\Delta_i=R_i-D_i\Lambda-\frac{\Gamma(x,y)}{g_y(0)},
\end{equation}
\[
\langle x\rangle_\lambda=\sum_i\lambda^ix_i,\qquad \langle x^2\rangle_\lambda=\sum_i\lambda^ix_i^2 .
\]
By \eqref{eq:PE3:dQ}, for an inactive coordinate $i$ one has $\partial_i\mathbf Q=-y\lvert x\rvert u_i+\Gamma+y(y-1)\beta_i+\partial_i\Psi(x)f_3$ and $\partial_iQ_i=g_y(0)$.
In case (G) the derivative $\partial_i\Psi(x)$ equals $e_2(x)$ for every inactive $i$.
So $\Delta_i=0$ for every inactive coordinate in the cases (G) and (R), and $\Delta_i=\partial_i\Psi(x)f_3/g_y(0)$ in case (L), where $\partial_i\Psi(x)=x_{i-2}x_{i-1}+x_{i-1}x_{i+1}+x_{i+1}x_{i+2}$.
At the nodes \eqref{eq:PE3:reps} the nonzero values of $\Delta_i$ at inactive coordinates in case (L) are
\begin{equation}\label{eq:PE3:excep}
\Delta_{-1}=\Delta_2=f_3\ \text{at }(e_0+te_1,b),\qquad
\Delta_{-1}=\Delta_2=\frac{f_3}{a}\ \text{at }(e_0+e_1,1),\qquad
\Delta_1=\frac{f_3}{a}\ \text{at }(e_0+e_2,1).
\end{equation}
For an active coordinate $i$ of a node of \eqref{eq:PE3:reps} one has $\partial_i\Psi(x)=0$, since the node has at most two nonzero coordinates, and \eqref{eq:PE3:dQ} gives
\begin{equation}\label{eq:PE3:active}
R_i=\frac{D_iu\,(2x_i-y)(\lvert x\rvert-x_i)+\Gamma-D_iu\,(x_i^2-yx_i)+y(y-1)D_i\beta}{g_y(x_i)} .
\end{equation}
The data that enter these formulas are collected in \cref{tab:PE3:nodes}.

\begin{table}[ht]
\centering
\begin{tabular}{lccccc}
\toprule
node & active $x_i$ & $\lvert x\rvert$ & $\Gamma$ & $g_y(0)$ & $g_y(x_i)$, $i$ active\\
\midrule
$(e_0,1)$ & $x_0=1$ & $1$ & $0$ & $a$ & $1-a$\\
$(ae_0,1)$ & $x_0=a$ & $a$ & $(a^2-a)u$ & $a$ & $a(a-1)$\\
$(e_0+te_1,b)$ & $x_0=1$, $x_1=t$ & $1+t$ & $(1-b)u+(t^2-bt)D_1u$ & $t$ & $1-t$, $t(t-1)$\\
$(e_0+e_\Delta,1)$ & $x_0=x_\Delta=1$ & $2$ & $0$ & $a$ & $1-a$\\
$(0,1)$ & none & $0$ & $0$ & $a$ & \\
$(\varepsilon,b)$ & all $x_i=1$ & $s$ & $s(1-b)f_1$ & & $1-t$\\
\bottomrule
\end{tabular}
\caption{The representative nodes of $Z$. The nodes $(e_0+e_\Delta,1)$, $\Delta=1,2$, occur in case (L) only.}\label{tab:PE3:nodes}
\end{table}

\begin{proposition}\label{app:PE3:prop4}
Let $(x,y)$ be one of the nodes \eqref{eq:PE3:reps} or the node $(0,1)$.
\begin{enumerate}[label=(\roman*)]
\item The combination of the columns of $Z$ with the coefficients $\xi$ takes at $(x,y)$ the value
\begin{align*}
\Omega^{\circ}={}&\Bigl[s\Pi_h\Lambda+\epsilon_hs\frac{\Gamma}{g_y(0)}+\sum_i\lambda^i\Delta_i\Bigr](\alpha_0+y\alpha_2)
+\Bigl(\sum_i\lambda^ix_iR_i\Bigr)\alpha_1
+R_y\bigl(\eta_0+y\eta_1+\langle x\rangle_\lambda\theta\bigr)\\
&+\sum_i\lambda^ix_iD_i\chi+\phi+y\psi+T_0\tau_0+\langle x\rangle_\lambda T_1\tau_1+\langle x^2\rangle_\lambda T_2\tau_2+\Omega^{\mathrm{sp}},
\end{align*}
where $\epsilon_h=1$ if $h=0$ and $\epsilon_h=0$ otherwise, where $R_y$, $T_0$, $T_1$, $T_2$ are given by \eqref{eq:PE3:R} and \eqref{eq:PE3:T}, and where $\Omega^{\mathrm{sp}}=0$ in the cases (G) and (R), while in case (L)
\[
\Omega^{\mathrm{sp}}=\sum_{\Delta=1}^{2}\Bigl[\sum_{j}x_j\bigl(\lambda^{j-\Delta}(R_{j-\Delta}+o_{j-\Delta})\,\varsigma_\Delta+\lambda^{j}(R_{j+\Delta}+o_{j+\Delta})\,\varsigma'_\Delta\bigr)+\sum_i\lambda^ix_ix_{i+\Delta}\,T_2\,\omega_\Delta\Bigr],
\]
with $R_i+o_i=D_i(\Lambda+o)+\Gamma/g_y(0)+\Delta_i$.
\item The value of $Z\xi$ at $(x,y)$ is
\begin{align*}
\Omega^{\circ}
&-\sum_{j}x_j\,\lambda^j\Bigl[\sum_{m=1}^{3}(\Lambda+o)_m\,\pi_{d_m}\,z^{d_mj}f_m+\pi_0\frac{\Gamma}{g_y(0)}\Bigr]\\
&-\sum_{j}x_j\sum_{i\ne j}\lambda^i\,\pi(z^{j-i},\lambda^{j-i})\,\Delta_i
-T_2\sum_{i<j}x_ix_j\,\lambda^i\,\varpi(z^{j-i},\lambda^{j-i}),
\end{align*}
where the last two sums are present in the cases (G) and (R) only, and in them $i$ and $j$ run over the active coordinates.
\item At the node $(0,1)$ this value is
\[
\frac{c}{1-b}\,(\eta_0+\eta_1)+\phi+\psi-\frac{c}{b(1-b)}\,\tau_0 .
\]
\end{enumerate}
\end{proposition}

\begin{proof}
(i) This is the same computation as in \cref{app:PE3:lem5}(ii), at a general node.
The columns $(Q_i,1)$ and $(Q_i,y)$ contribute $\sum_i\lambda^iR_i$ times $\alpha_0+y\alpha_2$.
By the definition of $\Delta_i$ and by $\sum_i\lambda^iD_i=s\Pi_h$, $\sum_i\lambda^i=\epsilon_hs$ we have
\[
\sum_i\lambda^iR_i=s\Pi_h\Lambda+\epsilon_hs\frac{\Gamma}{g_y(0)}+\sum_i\lambda^i\Delta_i .
\]
The other columns of the modes contribute the remaining terms of the first two lines.
In case (L) the ordered columns $(i\to i+\Delta)$ and $(i+\Delta\to i)$ have the entries $x_{i+\Delta}(R_i+o_i)$ and $x_i(R_{i+\Delta}+o_{i+\Delta})$, and their coefficients are $\lambda^i\varsigma_\Delta$ and $\lambda^i\varsigma'_\Delta$.
Summing over $i$ and writing $j=i+\Delta$ in the first sum and $j=i$ in the second gives $\Omega^{\mathrm{sp}}$.

(ii) By \cref{app:PE3:lem6} we have to subtract the pivot columns of $\mathcal E$ with the coefficients given there.
The ordered columns contribute
\[
\sum_jx_j\sum_{i}\lambda^i\,\pi(z^{j-i},\lambda^{j-i})\Bigl(D_i(\Lambda+o)+\frac{\Gamma}{g_y(0)}+\Delta_i\Bigr),
\]
where $i$ runs over the indices with $\{i,j\}\in\mathcal E$.
Put $i=j-m$.
The component number $m'$ of $D_{j-m}(\Lambda+o)$ is $z^{d_{m'}j}z^{-d_{m'}m}(\Lambda+o)_{m'}$.
So the terms with $D_i(\Lambda+o)$ and with $\Gamma$ sum to $\lambda^j$ times the bracket in the statement, by the definition \eqref{eq:PE3:pid} of $\pi_d$.
The terms with $\Delta_i$ give the second sum.
In case (L) a coordinate $i$ with $\Delta_i\ne0$ is active or is one of those in \eqref{eq:PE3:excep}, and in each case it differs by at most $2$ from every active coordinate $j$ of the node.
Such a pair $\{i,j\}$ is special, so these terms do not occur.
The transported columns of the monomials $x_ix_j$ contribute $x_ix_jT_2$ times their coefficients.
In case (L) two active coordinates of a node of \eqref{eq:PE3:reps} form a special pair, so there is no such term.

(iii) At $(0,1)$ all ratios $R_i$ vanish by \eqref{eq:PE3:dQ}.
Hence $R_y=c/(1-b)$ and $T_0=-c/b-c/(1-b)$, and no pivot column has a nonzero entry at this node.
\end{proof}

It remains to treat the node $(\varepsilon,b)$, where all coordinates are active.
Let $\Pi$ be the diagonal matrix with entry $1$ in the places $m$ with $d_m=0$ and $0$ elsewhere, so that $\sum_iD_i=s\Pi$.
Let $\psi_\varepsilon$ be the value of $\partial_i\Psi$ at $\varepsilon$, which is $\binom{s-1}2$ in case (G), $0$ in case (R) and $3$ in case (L).
By \eqref{eq:PE3:dQ} and \cref{tab:PE3:nodes} the ratios at $(\varepsilon,b)$ are $R_i=D_iR_\varepsilon$ with
\begin{equation}\label{eq:PE3:Reps}
R_\varepsilon=\frac{(2-b)(s-1)u-(1-b)u+s(1-b)f_1+b(b-1)\beta+\psi_\varepsilon f_3}{1-t} .
\end{equation}
At $\varepsilon$ one has $\mathbf C=-s(s-1)f_1$, $\mathbf B=c+s\Pi\beta$ and $\sum_iR_i=s\Pi R_\varepsilon$, and \eqref{eq:PE3:R}, \eqref{eq:PE3:T} give
\begin{align*}
R_y^{\varepsilon}&=\frac{-s(s-1)f_1+(2b-1)(c+s\Pi\beta)+\bigl(1-\tfrac{2b-1}{b}\bigr)s\Pi R_\varepsilon}{b(b-1)},\\
T_0^{\varepsilon}&=\frac1b\Bigl(\frac{-s(s-1)f_1-c-s\Pi\beta+(1+\tfrac1b)s\Pi R_\varepsilon}{b}-R_y^{\varepsilon}\Bigr),\\
T_1^{\varepsilon}&=\frac1b\Bigl(\frac{-c-s\Pi\beta-(a-\tfrac1b)s\Pi R_\varepsilon}{b}-R_y^{\varepsilon}\Bigr),\qquad
T_2^{\varepsilon}=\frac1b\Bigl(-\frac cb-R_y^{\varepsilon}\Bigr).
\end{align*}

\begin{proposition}\label{app:PE3:prop5}
The value of $Z\xi$ at $(\varepsilon,b)$ is
\begin{align*}
&s\Pi_hR_\varepsilon\,(\alpha_0+\alpha_1+b\alpha_2)+R_y^{\varepsilon}\,(\eta_0+b\eta_1+\epsilon_hs\,\theta)+s\Pi_h\chi+\phi+b\psi\\
&\quad+T_0^{\varepsilon}\tau_0+\epsilon_hs\,(T_1^{\varepsilon}\tau_1+T_2^{\varepsilon}\tau_2)
-s\sum_{m\in M_h}(R_\varepsilon+o)_m\,\pi_{d_m}f_m-\epsilon_h\,\lvert\mathcal E\rvert\,\varpi_0\,T_2^{\varepsilon}\\
&\quad+\sum_{\Delta=1}^{2}\Bigl[s\Pi_h(R_\varepsilon+o)\,\varsigma_\Delta+s\Pi_hD_\Delta(R_\varepsilon+o)\,\varsigma'_\Delta+\epsilon_hs\,T_2^{\varepsilon}\,\omega_\Delta\Bigr],
\end{align*}
where the last sum is present in case (L) only, $\lvert\mathcal E\rvert$ is $\binom s2$ in the cases (G) and (R) and $\binom s2-2s$ in case (L), and $\varpi_0$ is as in \cref{app:PE3:prop3}(iii).
\end{proposition}

\begin{proof}
The contributions of the columns of $Z$ are computed as before, with $x_i=1$ for all $i$, $\sum_i\lambda^iR_i=s\Pi_hR_\varepsilon$ and $\langle x\rangle_\lambda=\langle x^2\rangle_\lambda=\epsilon_hs$.
In case (L) the entries of the columns of the special pairs are $R_i+o_i=D_i(R_\varepsilon+o)$ and $T_2^{\varepsilon}$, and $\sum_i\lambda^iD_{i+\Delta}=s\Pi_hD_\Delta$.
By \cref{app:PE3:lem6} the ordered columns of $\mathcal E$ are subtracted with the total
\[
\sum_j\sum_{i}\lambda^i\,\pi(z^{j-i},\lambda^{j-i})\,D_i(R_\varepsilon+o)
=\sum_j\lambda^j\sum_{m=1}^{3}(R_\varepsilon+o)_m\,\pi_{d_m}z^{d_mj}f_m
=s\sum_{m\in M_h}(R_\varepsilon+o)_m\,\pi_{d_m}f_m ,
\]
by the substitution $i=j-m$ used in the proof of \cref{app:PE3:prop4}.
The transported columns of $\mathcal E$ are subtracted with the total $T_2^{\varepsilon}$ times the sum $\Sigma$ of their coefficients.
The shift maps the monomials $x_ix_j$ with $\{i,j\}\in\mathcal E$ to each other, and the vector of their coefficients in $Z\xi$ is multiplied by $\lambda^{-1}$ under the corresponding permutation, as in the proof of \cref{app:PE3:prop2}.
Hence $\Sigma=\lambda^{-1}\Sigma$, and $\Sigma=0$ unless $h=0$.
For $h=0$ every coefficient is $\varpi_0$ by \cref{app:PE3:lem6} and \cref{app:PE3:prop3}(iii), and $\Sigma=\lvert\mathcal E\rvert\,\varpi_0$.
\end{proof}

\Cref{app:PE3:lem5,app:PE3:lem6,app:PE3:lem7} and \cref{app:PE3:prop3,app:PE3:prop4,app:PE3:prop5} determine every entry of every block $Z_h$.
The rows of $Z_h$ are the three components of the value in \cref{app:PE3:prop4}(ii) at the nodes \eqref{eq:PE3:reps}, followed by the components in $M_h$ of the values in \cref{app:PE3:prop4}(iii) and in \cref{app:PE3:prop5}.
In characteristic $2$ the number $\lvert\mathcal E\rvert$ is computed as an integer and then reduced.

\medskip
The numbers $s$ and $h$ enter the blocks in three ways.
They enter as elements of $k$, through the scalars $c_1$, $c_3$, $\psi_\varepsilon$, $\lvert\mathcal E\rvert$, $\Psi(\varepsilon)$ and through the factors $s$ that appear explicitly.
They enter through $z$ and $\lambda=z^h$.
And they enter through the sums of \cref{app:PE3:lem7}, whose indices are reduced modulo $s$.
The next statement separates these three ways.
It is the reason why, in characteristic $p$, finitely many matrices cover all lengths $s$.
We write $\mathbb F$ for the prime field of $k$, and we regard $a$, $b$, $z$, $\lambda$, $\mathsf s$, $\mathsf h$ as independent variables.

\begin{proposition}\label{app:PE3:prop6}
Let $p\ge0$ be the characteristic of $k$.
\begin{enumerate}[label=(\roman*)]
\item In case (G) with $p\ne2,3$, and in case (L) with $p\ne2$, there are a matrix $\mathcal Z^{\mathrm{gen}}$ with entries in $\mathbb F(a,b,z,\lambda,\mathsf s)[\mathsf h]$ and matrices $\mathcal Z^{0}$, $\mathcal Z^{\mathrm{last}}$ with entries in $\mathbb F(a,b,z,\mathsf s)$, which do not depend on $s$ and $h$, such that
\[
Z_h=\mathcal Z^{\mathrm{gen}}(a,b,z,z^h,s,h)\ \ (1\le h\le s-2),\qquad
Z_0=\mathcal Z^{0}(a,b,z,s),\qquad Z_{s-1}=\mathcal Z^{\mathrm{last}}(a,b,z,s)
\]
for every admissible $s$ and every primitive $s$th root of unity $z$.
The entries of $\mathcal Z^{\mathrm{gen}}$ have degree at most one in $\mathsf h$.
\item In case (R) with $p\ne2$ the same holds with two matrices $\mathcal Z^{\mathrm{gen},0}$ and $\mathcal Z^{\mathrm{gen},1}$, used for $2\le h\le s-2$ according to whether $h$ is even or odd, and with three matrices $\mathcal Z^{0}$, $\mathcal Z^{\mathrm{first}}$, $\mathcal Z^{\mathrm{last}}$ for the special modes.
\item Consequently, if $p$ is odd, a block $Z_h$ of a general mode depends on $s$ and $h$ only through $z$, $\lambda$ and the residues
\[
N=s\bmod p,\qquad H=h\bmod p,
\]
and in case (R) also the parity of $h$.
A block of a special mode depends on $s$ only through $z$ and $N$.
\item If $p=2$, then in case (R) a block depends on $s$ and $h$ only through $z$, $\lambda$, the kind of the mode and the residues of $s$ and $h$ modulo $4$.
In case (L) it depends only on $z$, $\lambda$, the kind of the mode, the residue of $s$ modulo $4$ and the parity of $h$.
\item In each of the three constructions, the formal block of the general modes has the form $\mathcal M_0+\mathsf h\,\mathbf c\,\rho$, where $\mathcal M_0$ does not involve $\mathsf h$, $\mathbf c$ is a column and $\rho$ is a row; in case (R) this holds for each of the two matrices of (ii).
Consequently its determinant is a polynomial of degree at most one in $\mathsf h$, and its denominator does not involve $\mathsf h$.
\end{enumerate}
\end{proposition}

\begin{proof}
We go through the formulas of this subsection.
The scalars $c_1$, $c_3$, $\psi_\varepsilon$, $\lvert\mathcal E\rvert$ and $S_0$ are rational functions of $a$, $b$ and $s$.
Apart from polynomials in $a$ and $b$ and the factor $1+t-s$, their denominators divide $6$: the denominator $2$ occurs in $\binom s2$, $\binom{s-1}2$ and $S_0$, and the denominator $6$ occurs in $\binom s3$, which is used in case (G) only.
The vectors $\bar R$, $\bar T_d$, $\Omega$, the functions $\varpi$ and $\pi$, the data of \cref{tab:PE3:nodes} and the vectors in \cref{app:PE3:prop4,app:PE3:prop5} are rational functions of $a$, $b$, $z$, $\lambda$ and of $s$ as an element of $k$.
The values of $\pi$ and $\varpi$ that enter \cref{app:PE3:prop4}(ii) are taken at $z^{\pm1}$, $\lambda^{\pm1}$, and those subtracted in \cref{app:PE3:prop3}(i) at $z^{\pm1},z^{\pm2}$ and $\lambda^{\pm1},\lambda^{\pm2}$.
It remains to consider the sums $\pi_d$, which enter the blocks linearly.

(i) For $1\le h\le s-2$ the values of $S$ in \cref{app:PE3:prop3}(i) are $S_0$, $S_0+s-1$, $S_0+1$ and $S_0+h+d-i$.
They are polynomials of degree at most one in $h$.
In the zero mode $\lambda=1$ and the indices are $[i-d]$.
In the last mode $\lambda=z^{-1}$ and the indices are $[i-d+1-j]$, with $i-d+1-j\in\{-1,0,1,2\}$; the values are $S_0+1$, $S_0$, $S_0+s-1$ and $S_0+s-2$, since $s\ge3$.

(ii) Here $s$ is odd.
For $2\le h\le s-2$ and $d\in\{0,1,-1\}$ the residue $[-h-d]$ is $s-h-d$, which lies between $1$ and $s-1$.
So $E_{-h-d}=-1$ and $S_{[-h-d]}=S_0+h+d$, and $U_{[-h-d]}$ is $(s-1)/2$ if $h+d$ is even and $-(s+1)/2$ if $h+d$ is odd.
The residues $[-d]$ are $0$, $s-1$ and $1$, with the values given by \cref{app:PE3:lem7}.
In the zero mode both sets of indices are $[-d]$.
In the first mode the indices $[-1-d]$ are $s-1$, $s-2$ and $0$, and in the last mode the indices $[1-d]$ are $1$, $0$ and $2$.

(iii) follows from (i) and (ii), because a rational function over $\mathbb F$ takes the same value at $s$ and at $N$, and at $h$ and at $H$.

(iv) In characteristic $2$ the integers $(s\pm1)/2$ and $\lvert\mathcal E\rvert$ are determined modulo $2$ by $s$ modulo $4$.
In case (L) the index reductions are those of (i).
In case (R) the sum of \cref{app:PE3:lem7}(iv) has the index $r'$, which is $r/2$ if $r$ is even and $(r+s)/2$ if $r$ is odd, and the parity of $r'$ is determined by $r$ and $s$ modulo $4$.
The indices $r$ are those of (ii), so they are determined modulo $4$ by $s$ and $h$ modulo $4$ and by the kind of the mode.

(v) In a general mode $\mathsf h$ occurs only in the sums $\pi_d$, through the values $S_0+h+d-i$ of (i) and $S_0+h+d$ of (ii).
In the cases (G) and (L) these values occur with $j=0$ only, so the coefficient of $h$ in $\pi_d$ is $\rho=(\kappa_{00}+\kappa_{10})/K$ for both $d=0$ and $d=1$; the terms subtracted in case (L) do not involve $h$.
In case (R) the coefficient of $h$ in $\pi_d$ is $\rho=A_1'$ for each $d\in\{0,1,-1\}$.
In both cases $\rho$ is a row, a linear form in the scalars of the mode, that does not depend on $d$.
By \cref{app:PE3:prop4}(ii) the sums $\pi_d$ enter the rows of a general block only through the term $\sum_jx_j\lambda^j\bigl[\sum_m(\Lambda+o)_m\pi_{d_m}z^{d_mj}f_m+\pi_0\Gamma/g_y(0)\bigr]$.
Its coefficient of $h$ is $\sum_jx_j\lambda^j\bigl(D_j(\Lambda+o)+\Gamma/g_y(0)\bigr)\rho$, a column times $\rho$.
So the coefficient of $\mathsf h$ in the general block is a matrix of rank at most one.
For $\mathcal M=\mathcal M_0+\mathsf h\,\mathbf c\,\rho$ the determinant is multilinear in the columns, and each column is the corresponding column of $\mathcal M_0$ plus $\mathsf h$ times a multiple of $\mathbf c$.
Expanding, every term that uses $\mathbf c$ in two columns has two proportional columns and vanishes.
So $\det\mathcal M=\det\mathcal M_0+\mathsf h\,\rho\operatorname{adj}(\mathcal M_0)\mathbf c$, and the denominators of the entries do not involve $\mathsf h$.
\end{proof}

We call the matrices of \cref{app:PE3:prop6} the formal blocks of the construction.
In them the cyclic denominator $1-(-t)^s$ does not occur.
The only denominators that depend on $z$ and are not powers of $z$ come from $f(z)$, from $f(z^{-1})$ in case (R), from the pivots, and from the excluded terms in case (L).
They are $1+tz$, in case (R) also $z+t$ and $z+1$, and $z^m-1$ for $m=1$ in the cases (G) and (R) and for $m=1,2$ in case (L).

\subsubsection{Characteristic zero}\label{sec:app:PE3:zero}

In characteristic zero we use the global squarefree construction (G) with the fixed parameters $a=3$ and $b=2$, so that $t=7$ and $K=1/6$.
The idea is the following.
For these parameters the determinants of the three formal blocks of \cref{app:PE3:prop6}(i) have been computed exactly as rational functions of $s$, $h$, $z$ and $\lambda$.
Each of them is a product of simple factors and of one or two polynomials whose shape can be controlled.
For the general modes the critical polynomial is a cubic in $s$ whose leading coefficient dominates the other coefficients on the unit circle, so it cannot vanish when $z$ and $\lambda$ are complex numbers of modulus one and $s$ is large.
For the two special modes the critical polynomials have degree at most $7$ in $z$, while a primitive $s$th root of unity has degree $\varphi(s)>8$ over $\Q$ when $s>30$.

We begin with the scalar quantities.
For $a=3$, $b=2$ the conditions \eqref{eq:PE3:scalar} and $a\ne2$ hold for every $s\ne8$, since $1-(-7)^s\ne0$.
The values \eqref{eq:PE3:T2G} become
\begin{equation}\label{eq:PE3:T2zero}
\vartheta_1=-\frac{2s^2+17s-96}{2(s-8)},\qquad
\vartheta_3=\frac{s(s-1)(s-2)}{6(s-8)},\qquad
q_*=\frac{(s-4)(s^2-11s-144)}{6(s-8)} .
\end{equation}
Indeed $c_3=4\binom s3/(s-8)$ and $\beta_{(3)}=-c_3/8$, which give $\vartheta_3=c_3/2+2\beta_{(3)}=\binom s3/(s-8)$; the computation of $\vartheta_1$ is of the same kind, and $q_*=\vartheta_3+2\vartheta_1$ because $aK=1/2$.
The polynomial $s^2-11s-144$ has the discriminant $697$, which is not a square, so it has no integer root.
Hence $q_*\ne0$ for every integer $s\ge5$ other than $8$.

Next we display the polynomials that occur in the determinants.
Let
\begin{align*}
\mathcal L(s,h,z)={}&h\bigl[(8820s^3-2352s^2+174048s-28224)z^2+(504s^3+27216s^2-193536s+56448)z\\
&\qquad-108s^3-1824s^2+19488s-28224\bigr]\\
&+(-9751s^4+26509s^3-173754s^2+314776s-131712)z^2\\
&+(-378s^4-23506s^3+262276s^2-548464s+112896)z\\
&+145s^4+1861s^3-18890s^2+25816s+18816,
\end{align*}
and $\mathcal Q(s,z,\lambda)=\sum_{r=0}^{3}s^r\mathcal Q_r(z,\lambda)$ with
\begin{align*}
\mathcal Q_3={}&(1519z^2-1512z-7)\lambda^2+(21168z^2-21600z+432)\lambda-8575z^2+7560z+1015,\\
\mathcal Q_2={}&(-38857z^2+6552z+49)\lambda^2+(-63504z^2+64800z-1296)\lambda+60025z^2-24696z-3073,\\
\mathcal Q_1={}&(-269990z^2+192528z-3178)\lambda^2+(-155232z^2+174528z-19296)\lambda\\
&+58310z^2+37296z-14966,\\
\mathcal Q_0={}&(1498224z^2-1524096z+25872)\lambda^2+(1580544z^2-1741824z+161280)\lambda\\
&+82320z^2-217728z+135408.
\end{align*}
Further let $\mathcal P_0(s,z)\in\Z[s,z]$ be the polynomial of degree $13$ in $s$ and $4$ in $z$, and $\mathcal P_1(s,z)\in\Z[s,z]$ the polynomial of degree $10$ in $s$ and $7$ in $z$, that are stored in the certificate files described in \cref{app:PE3:rem1}.
We need two of their coefficients.
The coefficient of $z^0$ in $\mathcal P_0$ is
\begin{align*}
&-525s^{13}+18454s^{12}-196819s^{11}+1746588s^{10}-10875524s^9+5056867s^8+175096066s^7\\
&-2424291159s^6+23790774548s^5-107145588668s^4+260131528224s^3\\
&-496988513280s^2+791424442368s-546236006400,
\end{align*}
and the coefficient of $z^1$ in $\mathcal P_1$ is
\begin{align*}
&279720s^{10}-4312476s^9+9052053s^8+301165513s^7+3244859214s^6-48570100517s^5\\
&-44791005711s^4+2808404401252s^3-11969952609636s^2+9422213286528s-1005849508608 .
\end{align*}

\begin{proposition}\label{app:PE3:prop7}
Let $a=3$, $b=2$, and let $\mathcal Z^{\mathrm{gen}}$, $\mathcal Z^{0}$, $\mathcal Z^{\mathrm{last}}$ be the formal blocks of \cref{app:PE3:prop6}(i) for the construction (G) over $\Q$, with $\mathsf s$, $\mathsf h$ written $s$, $h$.
In the field $\Q(s,h,z,\lambda)$ one has
\begin{align}
\det\mathcal Z^{\mathrm{gen}}&=-\frac{s(s-1)(s-2)\,(7\lambda+1)\,\mathcal L(s,h,z)\,\mathcal Q(s,z,\lambda)}{448\,(s-8)^2(s-4)(s^2-11s-144)\,(7z+1)^3},\label{eq:PE3:detgen}\\
\det\mathcal Z^{0}_{[13]}&=\frac{s^3(s-1)^3(s-2)^4\,\mathcal P_0(s,z)}{18144\,(s-8)^4(s-4)(s^2-11s-144)\,(z-1)(7z+1)^2},\label{eq:PE3:detzero}\\
\det\mathcal Z^{\mathrm{last}}&=\frac{s(s-1)(s-2)\,(z+7)\,\mathcal P_1(s,z)}{7056\,z^3(s-8)^2(s-4)(s^2-11s-144)\,(z-1)(7z+1)^3},\label{eq:PE3:detlast}
\end{align}
where $\mathcal Z^{0}_{[13]}$ is the square matrix formed by the first $13$ of the $16$ columns of $\mathcal Z^{0}$.
\end{proposition}

\begin{proof}
These are identities between explicit rational functions, and they are established by an exact computation, which is described in \cref{app:PE3:rem1}.
The entries of the three matrices are computed from the formulas of \cref{sec:app:PE3:entries} in the field $\Q(s,h,z,\lambda)$, respectively $\Q(s,z)$.
The denominators of each row are cleared by their least common multiple, the determinant of the resulting matrix of polynomials is computed by fraction-free elimination, in which every division is an exact division of polynomials by the previous pivot, and the result is divided by the product of the row denominators.
The quotient is equal to the right side.
\end{proof}

\begin{remark}\label{app:PE3:rem1}
The computation behind \cref{app:PE3:prop7} is stored in the following files of the directory \texttt{29\_round70\_sources}:
\begin{itemize}
\item \texttt{continuation\_round70\_fourier\_generic\_3\_2\_None\_None.json},
\item \texttt{continuation\_round70\_fourier\_zero\_3\_2\_None\_None.json},
\item \texttt{continuation\_round70\_fourier\_last\_3\_2\_None\_None.json},
\item \texttt{continuation\_round70\_three\_uniform\_factors.json}.
\end{itemize}
Each of the first three files contains the numerator and the denominator, as expanded polynomials with integer coefficients in $s$, $h$, $z$, $\lambda$, of the determinant of the corresponding formal block at $a=3$, $b=2$; for the zero mode it is the determinant of the first $13$ columns.
The fourth file contains the polynomials $\mathcal L$, $\mathcal Q$, $\mathcal P_0$, $\mathcal P_1$ in full, the coefficient vectors used in the proof of \cref{app:PE3:thm1} below and the $\ell^1$ norms of $\mathcal Q_0$, $\mathcal Q_1$, $\mathcal Q_2$.
The determinants were computed exactly, as described in the proof of \cref{app:PE3:prop7}, the factorizations were checked by polynomial arithmetic, and the source package contains a program that repeats the symbolic computation and compares the result with the stored rational functions.
In addition, an independent implementation of the entries evaluated the three determinants at $33$ rational points and found agreement; this is a consistency check and not part of the proof.
The computation establishes the three identities of rational functions and nothing about other values of $a$ and $b$.
\end{remark}

We now choose the root of unity.
For $s\ge35$ let
\[
\nu=\frac{s-1}2\ \text{if $s$ is odd},\qquad \nu=\frac s2-1\ \text{if }4\mid s,\qquad \nu=\frac s2-2\ \text{if }s\equiv2\pmod 4,
\]
and $z=\exp(2\pi i\nu/s)\in\C$.
In each case $\gcd(\nu,s)=1$.
For odd $s$ a common divisor of $\nu$ and $s$ divides $s-2\nu=1$.
In the other two cases $\nu$ is odd and $s-2\nu$ is $2$ or $4$, so a common divisor is odd and divides $4$.
So $z$ is a primitive $s$th root of unity.
Moreover $1/3\le\nu/s<1/2$, since $s\ge35$.
Hence $z$ is not real, and $\lvert z-1\rvert=2\sin(\pi\nu/s)\ge2\sin(\pi/3)>1$.

\begin{lemma}\label{app:PE3:lem8}
If $s>30$, then $\varphi(s)>8$.
\end{lemma}

\begin{proof}
Suppose $\varphi(s)\le8$.
For a prime power $q^e$ dividing $s$ exactly, $\varphi(q^e)=q^{e-1}(q-1)$ divides $\varphi(s)$.
So every prime divisor $q$ of $s$ has $q-1\le8$, that is, $q\in\{2,3,5,7\}$, and the product of the values $\varphi(q^e)$ is at most $8$.
If $7$ divides $s$, then $\varphi(7^e)\ge6$, so $e=1$ and the remaining factor of $s$ has totient $1$, which gives $s\le14$.
If $5$ divides $s$ and $7$ does not, then $e=1$ for $q=5$ and the remaining factor has totient at most $2$, so it divides $4$ or $6$, and $s\le30$.
If $s=2^e3^f$, then $\varphi(s)\le8$ gives $s\in\{1,2,3,4,6,8,9,12,16,18,24\}$.
In all cases $s\le30$.
\end{proof}

\begin{theorem}\label{app:PE3:thm1}
Let $s\ge35$, and let $z$ be the primitive $s$th root of unity chosen above.
For the construction (G) with $a=3$, $b=2$ and $w_i=z^i$ the transported differential of the new layer is onto.
Consequently, for every algebraically closed field $k$ of characteristic zero, $\mathcal P_{s,3}$ implies $\mathcal P_{s+1,3}$ over $k$.
\end{theorem}

\begin{proof}
The conditions \eqref{eq:PE3:scalar}, $a\ne2$ and $q_*\ne0$ hold by \eqref{eq:PE3:T2zero}.
By \cref{app:PE3:prop1}(v) and \cref{app:PE3:prop2} it suffices to show that every block $Z_h$ is onto, and by \cref{app:PE3:prop6}(i) the blocks are the formal blocks evaluated at our values of $s$, $h$, $z$ and $\lambda=z^h$.
The formulas of \cref{sec:app:PE3:entries} divide only by nonzero integers and by $s-8$, $q_*$, powers of $z$ and $\lambda$, $7z+1$ and $z^{\pm1}-1$.
None of these vanishes at our values, because $\lvert z\rvert=\lvert\lambda\rvert=1$ and $z\ne1$.
So the entries of the formal blocks are regular at our values, the identities of \cref{app:PE3:prop7} may be evaluated there, and it suffices to show that the right sides of \eqref{eq:PE3:detgen}, \eqref{eq:PE3:detzero} and \eqref{eq:PE3:detlast} do not vanish.
Their denominators do not vanish, and neither do the factors $s$, $s-1$, $s-2$, $7\lambda+1$ and $z+7$.

General modes, $1\le h\le s-2$.
For fixed integers $s$ and $h$ the polynomial $\mathcal L$ is a quadratic polynomial in $z$ with real coefficients $\mathcal L=\mathcal L_2z^2+\mathcal L_1z+\mathcal L_0$, and $\mathcal L_0$ and $\mathcal L_2$ are affine functions of $h$.
Written in powers of $s-35$, the coefficient $\mathcal L_0$ is
\[
145(s-35)^4+22053(s-35)^3+1229101(s-35)^2+29905099(s-35)+268952082
\]
at $h=1$ and
\[
37(s-35)^4+5433(s-35)^3+302761(s-35)^2+7531111(s-35)+70198674
\]
at $h=s-2$, and the coefficient $\mathcal L_2$ is
\[
-\bigl(9751(s-35)^4+1329811(s-35)^3+68136411(s-35)^2+1554301021(s-35)+13316644446\bigr)
\]
at $h=1$ and
\[
-\bigl(931(s-35)^4+123823(s-35)^3+6153567(s-35)^2+135428209(s-35)+1113772254\bigr)
\]
at $h=s-2$.
These four expressions are obtained by substituting $h=1$ and $h=s-2$ in $\mathcal L$ and expanding around $s=35$.
So for $s\ge35$ we have $\mathcal L_0>0$ and $\mathcal L_2<0$ at $h=1$ and at $h=s-2$, and since both are affine in $h$, also for every $h$ in between.
Then $\mathcal L_1^2-4\mathcal L_0\mathcal L_2>0$, so both roots of the quadratic polynomial are real.
Since $z$ is not real, $\mathcal L(s,h,z)\ne0$.

The leading coefficient factors as $\mathcal Q_3=(z-1)\,\mathcal R$ with
\[
\mathcal R=1519\lambda^2z+7\lambda^2+21168\lambda z-432\lambda-8575z-1015 .
\]
Since $\lvert z\rvert=\lvert\lambda\rvert=1$, the term $21168\lambda z$ has modulus $21168$, and the other five terms have moduli adding up to $1519+7+432+8575+1015=11548$.
So $\lvert\mathcal R\rvert\ge9620$ and $\lvert\mathcal Q_3\rvert\ge9620\lvert z-1\rvert\ge9620$.
For $r=0,1,2$ the modulus of $\mathcal Q_r(z,\lambda)$ is at most the sum of the absolute values of its coefficients, which is $6967296$, $925324$ and $262852$ respectively.
Hence
\[
\lvert\mathcal Q(s,z,\lambda)\rvert\ge9620s^3-262852s^2-925324s-6967296 .
\]
At $s=35$ the right side is $412457500-361347336>0$.
After division by $s^2$ the right side becomes $9620s-262852-925324/s-6967296/s^2$, which increases with $s$.
So $\mathcal Q(s,z,\lambda)\ne0$ for all $s\ge35$ and all $\lambda$ of modulus one.
By \eqref{eq:PE3:detgen} every block of a general mode is invertible.

Special modes.
Written in powers of $s-35$, all coefficients of the constant term of $\mathcal P_0$ in $z$ are negative, and all coefficients of the coefficient of $z$ in $\mathcal P_1$ are positive; the two vectors are
\begin{gather*}
-(525,\,220421,\,42609889,\,5019704077,\,401890004224,\,23079425167193,\,977414289260824,\\
30882477365309139,\,727257906761022117,\,12590974031216845018,\,155515966988021574171,\\
1294851796860786304560,\,6494417413902147732282,\,14755570026498061742520),\\
(279720,\,93589524,\,14070187113,\,1251814948753,\,73004646763799,\,2916954297424348,\\
80896891549000439,\,1538356480633545337,\,19206900568379110349,\\
142257194330631920358,\,474943970081406422772),
\end{gather*}
from the highest power of $s-35$ to the constant.
So for every integer $s\ge35$ the polynomials $\mathcal P_0(s,z)$ and $\mathcal P_1(s,z)$ are nonzero polynomials in $z$ with rational coefficients, of degree at most $4$ and $7$.
A primitive $s$th root of unity is a root of the cyclotomic polynomial of order $s$, which is irreducible over $\Q$ and has degree $\varphi(s)$.
By \cref{app:PE3:lem8} $\varphi(s)>8$, so $z$ is not a root of a nonzero rational polynomial of degree at most $8$.
Hence $\mathcal P_0(s,z)\ne0$ and $\mathcal P_1(s,z)\ne0$.
By \eqref{eq:PE3:detzero} the first $13$ columns of $Z_0$ are independent, and by \eqref{eq:PE3:detlast} the block $Z_{s-1}$ is invertible.

All blocks are onto, so $Z$ is onto, the residual matrix is onto by \cref{app:PE3:prop1}(v), and the transported differential is onto by \cref{app:PE3:lem3}.
All entries of this matrix lie in the field $\Q(z)$.
If $k$ is an algebraically closed field of characteristic zero, it contains a primitive $s$th root of unity, and there is an embedding of $\Q(z)$ into $k$.
The image of the configuration under this embedding is a configuration of the same kind over $k$, and a nonzero minor stays nonzero.
So the transported differential of a new layer over $k$ is onto, and \cref{app:PE3:lem1} gives the implication.
\end{proof}

\begin{theorem}\label{app:PE3:char0}
Let $k$ be an algebraically closed field of characteristic zero.
Then $\mathcal P_{e,3}$ holds over $k$ for every $e\ge5$.
\end{theorem}

\begin{proof}
By \cref{sec:app:PE1}, $\mathcal P_{e,3}$ holds over every algebraically closed field for $5\le e\le35$, since the chain of starting cases proved there reaches embedding dimension $36$.
For $e\ge36$ we argue by induction on $e$, using \cref{app:PE3:thm1} with $s=e-1\ge35$.
\end{proof}

By \cref{loc:S08:upper}, \cref{app:PE3:char0} gives the statements of \cref{src:15.5} about the row $g=C_e-e-3$ in characteristic zero: the coefficient ring map is injective over $\Q$, and descent applies over every nonzero commutative $\Q$-algebra.
The theorem says nothing about positive characteristic.
The argument with the modulus of $\mathcal Q$ uses complex roots of unity, and the argument for the special modes uses the irreducibility of the cyclotomic polynomials over $\Q$, which does not hold over $\F_p$ in general.

\subsubsection{The separable constructions in positive characteristic}\label{sec:app:PE3:sep}

In characteristic $p>0$ the proof of \cref{app:PE3:thm1} breaks down at both of its ends.
There is no modulus to bound, and a primitive $s$th root of unity can have small degree over $\F_p$, so that it may be a root of the special determinants.
Instead one keeps $a$ and $b$ free and asks only that each block have a nonzero determinant for some choice of them.
In this subsection we state exactly what is needed, first for one length $s$ and then uniformly in $s$, and we list the cases that the certificates of \cref{sec:app:PE5} settle.
Throughout, $k$ is an algebraically closed field of characteristic $p$, one of the three constructions of \cref{app:PE3:def3} is fixed, $s$ is not divisible by $p$, and $z\in k$ is a primitive $s$th root of unity.
In case (G) the directions are $w_i=z^i$, so all three constructions are cyclic in the sense of \cref{sec:app:PE3:fourier}.
For each residue $h$ modulo $s$ we let $r_h$ be the number of rows of the block $Z_h$, as in \cref{tab:PE3:sizes}, and we call a set of $r_h$ columns of $Z_h$ a maximal minor.

We regard $a$ and $b$ as indeterminates, and we write $t=b(1+a)-1$ as before.
Then $q_*$, defined in \cref{app:PE3:prop1}, is an element of the field $k(a,b)$.
Suppose that $q_*\ne0$ in $k(a,b)$.
The formulas of \cref{sec:app:PE3:entries} divide only by the following quantities: the polynomials $a$, $1-a$, $2-a$, $b$, $1-b$, $t$, $1-t$, $1+t$, $1+t-s$ and $1+tz$, in case (R) also $z+t$; the scalar $q_*$; powers of $z$ and $\lambda$; the constants $z^{\pm1}-1$, in case (L) also $z^{\pm2}-1$, and in case (R) also $1+z^{\pm1}$; and the integer $2$ when $p$ is odd.
All of them are nonzero elements of $k(a,b)$.
Indeed $s$ is at least $3$ in (G), odd in (R) and at least $5$ in (L), so $z^{\pm1}\ne1$, $z^{\pm2}\ne1$ in case (L) and $z^{\pm1}\ne-1$ in case (R).
So the formulas define, for each residue $h$ modulo $s$, a matrix $Z_h^{\natural}$ with entries in $k(a,b)$.
At every point $(a,b)\in k^2$ at which \eqref{eq:PE3:scalar} holds, $a\ne2$, and none of these quantities vanishes, the block $Z_h$ of the layer with these parameters is the value of $Z_h^{\natural}$, by \cref{app:PE3:prop3,app:PE3:prop4,app:PE3:prop5}.

\begin{theorem}\label{app:PE3:separable}
Suppose that $q_*\ne0$ in $k(a,b)$, and that for every residue $h$ modulo $s$ some maximal minor of $Z_h^{\natural}$ has a nonzero determinant $\delta_h\in k(a,b)$.
Then the set of points $(a,b)\in k^2$ at which \eqref{eq:PE3:scalar} holds, $a\ne2$, $q_*\ne0$, none of the quantities listed above vanishes and every $\delta_h$ is defined and nonzero, is a nonempty Zariski open subset of $k^2$.
For every $(a,b)$ in this set the transported differential of the new layer is onto.
In particular $\mathcal P_{s,3}$ implies $\mathcal P_{s+1,3}$ over $k$.
\end{theorem}

\begin{proof}
Each of the conditions says that a certain polynomial in $a$ and $b$ does not vanish at the point.
The polynomials are the following: $a$, $a-1$, $a-2$, $b$, $b-1$, $t$, $t-1$, $1+t$, $1+t-s$ and $1-(-t)^s$; the numerator and the denominator of $q_*$; the denominators of the entries of the matrices $Z_h^{\natural}$, which are products of the quantities listed before the theorem; and the numerators of the $\delta_h$, written as reduced fractions.
At a point where all entries of $Z_h^{\natural}$ are regular, $\delta_h$ is regular and its value is the determinant of the evaluated minor.
None of these polynomials is the zero polynomial.
For the first ones this is clear, and $1-(-t)^s$ takes the value $1$ when $t=0$.
For the others it holds by the hypotheses and by the discussion before the theorem.
There are finitely many of them, since the residues $h$ are finitely many.
Their product is a nonzero polynomial, and since $k$ is infinite it does not vanish at some point of $k^2$.
So the set of the theorem, which is the complement of the zero set of this product, is open and nonempty.

Let $(a,b)$ be a point of it.
Then the hypotheses of \cref{app:PE3:prop1}(v) and of \cref{app:PE3:prop2} hold.
Every block $Z_h$ is the value of $Z_h^{\natural}$, and it has $r_h$ independent columns, so it is onto.
By \cref{app:PE3:prop2} the matrix $Z$ is onto, by \cref{app:PE3:prop1}(v) the residual matrix is onto, and by \cref{app:PE3:lem3} the transported differential is onto.
\Cref{app:PE3:lem1} gives the implication.
\end{proof}

All modes are treated with one and the same pair $(a,b)$.
Each mode only needs its own determinant to be a nonzero rational function, so that it has a nonempty open set of good parameters, and the common parameter is taken in the intersection of these finitely many open sets.
The cyclic denominator $1-(-t)^s$ enters only at this last step.

The hypotheses of \cref{app:PE3:separable} concern one length $s$ and one root $z$.
To obtain statements for infinitely many lengths we use the formal blocks of \cref{app:PE3:prop6}.
Let $p$ be odd and let $N\in\F_p$ be nonzero.
In the formulas of \cref{sec:app:PE3:entries} we write $N$ for $s$ wherever $s$ occurs as an element of the field, we reduce the indices of the sums of \cref{app:PE3:lem7} as in the proof of \cref{app:PE3:prop6}, and we keep $z$ and $\lambda$ as indeterminates.
For a general mode we also write $H\in\F_p$ for $h$ and, in case (R), fix the parity of $h$.
We call the data consisting of the construction, the kind of the mode, the residue $N$, and for a general mode the residue $H$ and in case (R) the parity, a formal state.
When $p=2$, the residues are replaced by the data of \cref{app:PE3:prop6}(iv).
The admissible domain of a formal state is the set of pairs $(z,\lambda)\in k^2$, or of values $z\in k$ for a special mode, described in \cref{tab:PE3:summary}.
For every length $s\equiv N\pmod p$ of the construction, every primitive $s$th root $z$ and every mode $h$ of the given kind with $h\equiv H$, the pair $(z,z^h)$ lies in the admissible domain of the state of $h$.
For example, a general mode of (G) has $1\le h\le s-2$, so $z^h\ne1$ and $z^h\ne z^{-1}$.

\begin{table}[ht]
\centering
\small
\begin{tabular}{>{\raggedright\arraybackslash}p{2.6cm}>{\raggedright\arraybackslash}p{3.7cm}>{\raggedright\arraybackslash}p{3.7cm}>{\raggedright\arraybackslash}p{3.7cm}}
\toprule
 & (G) global squarefree & (R) reciprocal & (L) local squarefree\\
\midrule
lengths $s$ & $s\ge3$ & $s\ge3$ odd & $s\ge5$\\
$q_*$ & $\vartheta_3+\vartheta_1/(aK)$ & $(t_2)_2+(t_2)_3-(t_c)_1-2(t_2)_1$ & $\dfrac{-c_3(a-1)}{b(1-b)(a+1)}$\\
$q_*$ depends on & $a,b,s$ & $a,b,s,z$ & $a,b,s$\\
poles in $z$ & $1+tz$ & $1+tz$, $z+t$ & $1+tz$\\
general modes & $1\le h\le s-2$ & $2\le h\le s-2$ & $1\le h\le s-2$\\
special modes & $0$, $s-1$ & $0$, $1$, $s-1$ & $0$, $s-1$\\
domain, $z$ & $z\ne0,1$ & $z\ne0,\pm1$ & $z\ne0$, $z^m\ne1$ for $m\le4$\\
domain, $\lambda$ & $\lambda\ne0,1,z^{-1}$ & $\lambda\ne0,1,z,z^{-1}$ & $\lambda\ne0,1,z^{-1}$\\
minor of zero mode & first $13$ of $16$ columns & first $11$ of $14$ & first $19$ of $22$\\
state data, $p$ odd & $N$, $H$; $p\ne3$ & $N$, $H$, parity of $h$ & $N$, $H$\\
\bottomrule
\end{tabular}
\caption{The three separable constructions. The blocks of the other modes are square. In case (L) the value $\lambda=z$ belongs to the general mode $h=1$.}\label{tab:PE3:summary}
\end{table}

\begin{corollary}\label{app:PE3:cor1}
Let $p$ be as in \cref{app:PE3:prop6}, that is, $p\ge5$ for the construction (G).
Fix a construction and a formal state $\sigma$.
Suppose that for every $(z,\lambda)$ in the admissible domain of $\sigma$ the scalar $q_*$ and the determinant of the maximal minor of \cref{tab:PE3:summary} of the formal block of $\sigma$, evaluated at $(z,\lambda)$, are nonzero elements of $k(a,b)$.
If this holds for all formal states with a given residue $N$, then $\mathcal P_{s,3}$ implies $\mathcal P_{s+1,3}$ over $k$ for every length $s$ of the construction with $s\equiv N\pmod p$.
\end{corollary}

\begin{proof}
Let $s\equiv N\pmod p$ be a length of the construction, and let $z$ be a primitive $s$th root of unity in $k$.
For a residue $h$ modulo $s$ let $\sigma$ be the state of $h$.
By \cref{app:PE3:prop6} the matrix $Z_h^{\natural}$ is the formal block of $\sigma$ evaluated at $(z,z^h)$, and $q_*$ is the value of the formal $q_*$.
The evaluation is defined because the pair lies in the admissible domain, on which the quantities that depend on $z$ and $\lambda$ in the list before \cref{app:PE3:separable} do not vanish.
So the hypotheses of \cref{app:PE3:separable} hold, and it gives the implication.
\end{proof}

The hypothesis of \cref{app:PE3:cor1} concerns infinitely many points $(z,\lambda)$, but it is a statement about finitely many polynomials.
Multiply each row of the formal minor by a common denominator of its entries, take the determinant, and multiply it by the numerator of $q_*$.
The result is a polynomial in $a$, $b$, $z$ and $\lambda$, which we write as a polynomial in $a$ and $b$ whose coefficients are polynomials in $z$ and $\lambda$.
If at every admissible point $(z,\lambda)$ some of these coefficients does not vanish, then the hypothesis of \cref{app:PE3:cor1} holds for the state.
Indeed the row denominators are products of the quantities listed before \cref{app:PE3:separable}, and none of these vanishes identically at an admissible point once the numerator of $q_*$ does not.
So it suffices that these coefficients have no common zero on the admissible domain, which is the statement that the determinants of the modes have no common root.
\Cref{sec:app:PE5} proves it for the cases listed below by exact certificates.
In a general mode the determinant is affine in the mode residue $H$ by \cref{app:PE3:prop6}(v), with a denominator that does not involve $H$, and this is used there to treat all residues $H$ at once.

\begin{corollary}\label{app:PE3:cor2}
Let $k$ be an algebraically closed field of characteristic $p$.
In each of the following cases $\mathcal P_{s,3}$ implies $\mathcal P_{s+1,3}$ over $k$.
\begin{enumerate}[label=(\roman*)]
\item The global squarefree construction: $p\in\{5,7,11,13,17,19,23,29\}$, and $s\ge3$ with $s\bmod p\notin\{0,1,2\}$.
\item The reciprocal construction: $p=2$ and every odd $s\ge3$; $p=3$ and every odd $s\ge3$ that is not divisible by $3$; $p\in\{5,7\}$ and every odd $s\ge3$ with $s\bmod p\in\{1,2\}$.
\item The local squarefree construction: $p\in\{3,5,7\}$, and $s\ge5$ with $s\bmod p\in\{1,2\}$.
\end{enumerate}
In particular, for $p\in\{3,5,7\}$ the implication holds for every $s\ge5$ that is not divisible by $p$, and for $p=2$ it holds for every odd $s\ge3$.
\end{corollary}

\begin{proof}
For each listed prime and construction, \cref{sec:app:PE5} proves the hypothesis of \cref{app:PE3:cor1} for every formal state with the listed residues: for (i) with the general states of all residues $H$ and the two special states, for (ii) and (iii) likewise with the data of \cref{tab:PE3:summary}, and for $p=2$ with the data of \cref{app:PE3:prop6}(iv).
\Cref{app:PE3:cor1} then gives (i), (ii) and (iii).
For $p=3$ the residues $1$ and $2$ are all nonzero residues, so (iii) covers every $s\ge5$ prime to $3$.
For $p=5$ and $p=7$ the residues $3,\dots,p-1$ are covered by (i) and the residues $1$, $2$ by (iii).
For $p=2$ the statement is (ii).
\end{proof}

\begin{remark}\label{app:PE3:rem2}
\Cref{app:PE3:cor2} is all that the three cyclic constructions give in this part of the appendix.
Lengths $s$ divisible by $p$, where no primitive $s$th root of unity exists, are treated by the construction with an appended coordinate in \cref{sec:app:PE4}.
The global squarefree construction is not used at the residues $s\equiv1,2\pmod p$, and the reciprocal construction is used for odd $s$ only, because the factor $v+1$ of its pair pivots in \cref{app:PE3:prop1}(iii) vanishes at the pairs $\{i,i+s/2\}$ when $s$ is even.
The separable lengths of the other primes through $89$, and all separable lengths in every characteristic outside a fixed finite set of primes, are covered in \cref{sec:app:PE5} by further certificates for the global and the local construction.
They verify the hypothesis of \cref{app:PE3:separable}, either through \cref{app:PE3:cor1} or, for large $s$, for one suitably chosen primitive root $z$.
\end{remark}

\subsection{The construction with an appended coordinate}\label{sec:app:PE4}

This part of the appendix proves what the fourth step of \cref{loc:S08:upper} asserts about the construction with an appended coordinate.
The cyclic constructions of \cref{sec:app:PE3} pass from $\mathcal P_{s,3}$ to $\mathcal P_{s+1,3}$ with the help of a primitive root of unity whose order is the number $s$ of old coordinates.
In characteristic $p$ such a root exists only if $p$ does not divide $s$.
The steps with $p\mid s$ are called inseparable, and they need a different layer of new points.

The idea is to let the cyclic group act on the first $s-1$ coordinates only.
Its order $r=s-1$ is prime to $p$.
On these coordinates we use the local squarefree construction of \cref{sec:app:PE3}.
The last coordinate is appended to the cycle.
It gets a direction of its own, with a free parameter $W$, and it does not occur in the squarefree cubic.
The appended coordinate destroys the cyclic symmetry of the matrix of the step, but the damage can be controlled.
After the two eliminations of \cref{sec:app:PE3}, every entry of the matrix is a combination of $W^{-1}$, $1$ and $W$.
In the coordinates adapted to the characters of the cyclic group, the terms with $W^{-1}$ send a character to the next one and the terms with $W$ send it to the preceding one.
After some rows are multiplied by $W^{-1}$, the matrix is a polynomial in $W^{-1}$, and at $W^{-1}=0$ it splits into square blocks of size $15$, one for each character except the first and the last, and one block with $45$ rows and $48$ columns.
We call them the interior blocks and the exceptional block.
The exceptional block does not have full rank at $W^{-1}=0$.
Its rank there is at most $43$ in characteristic two and at most $39$ in odd characteristic.
These bounds are the rank ceilings of \cref{loc:S08:upper}.
The missing rank, which is $2$ or $6$, has to come from the terms of first order in $W^{-1}$, which we call the first jet.
A rank that is smaller than the number of rows is not an open condition on the parameters of the construction.
The ceilings make it one, and for this reason they have to be proved as identities and cannot be read off from samples.

The text is organized as follows.
\Cref{sec:app:PE4:config,sec:app:PE4:residual,sec:app:PE4:pairs} define the layer and carry out the two eliminations, of the coordinates of the new points and of the pairs of old coordinates.
\Cref{sec:app:PE4:laurent,sec:app:PE4:shifts} compare the result with the matrix of the cycle of length $r$ and compute all new entries.
\Cref{sec:app:PE4:leading,sec:app:PE4:lift} separate the blocks at $W^{-1}=0$ and show how the first jet lifts the exceptional block to full rank.
\Cref{sec:app:PE4:ceilings} proves the two rank ceilings, and \cref{sec:app:PE4:common} shows that one pair of parameters serves all blocks of a step.
\Cref{sec:app:PE4:integer} applies this in every characteristic that does not divide a fixed nonzero integer.
\Cref{sec:app:PE4:summary} collects the results in \cref{app:PE4:appended} and says what is left to the certificates of \cref{sec:app:PE5}, among them those for the characteristics two and three.

We keep the notation of \cref{loc:S08:upper} and of \cref{sec:app:PE3}.
Throughout, $k$ is an algebraically closed field of characteristic $p>0$, and $s\ge6$ is an integer divisible by $p$.
We put $r=s-1$, so that $r\ge5$ and $r=-1$ in $k$, and we fix a primitive $r$th root of unity $z\in k$.
The old coordinates are $x_0,\dots,x_{r-1}$ and $x_\infty$.
The indices $0,\dots,r-1$ are read modulo $r$; we call these coordinates cyclic and $x_\infty$ the appended coordinate.
We write $I=\{0,\dots,r-1,\infty\}$ for the set of all indices, $e_i$ with $i\in I$ for the coordinate vectors of $k^s$, and
\[
\varepsilon=e_0+\dots+e_{r-1},\qquad \lvert x\rvert=\sum_{i\in I}x_i .
\]
The standard basis of $k^3$ is $f_1,f_2,f_3$, and $v_1,v_2,v_3$ are the components of a vector $v\in k^3$.
As in \cref{sec:app:PE3} a matrix is called onto if its rows are linearly independent.
Rows and columns of the matrices that carry numbers are numbered from $0$, which is the numbering of the certificate files.
As in \cref{sec:app:PE3}, the letter $h$ is the index of a character of the cyclic group, and $c$ and $\beta$ are coefficients of an affine interpolant.
The letter $W$ is the parameter of the appended direction.
The objects of \cref{sec:src:15.1} that are denoted by these letters do not occur in this subsection.

\subsubsection{The layer with an appended coordinate}\label{sec:app:PE4:config}

We recall the frame.
Let $X_1\subset k^s$ be unisolvent for quadratics, $X_b\subset k^s$ unisolvent for affine functions, $b\in k$ different from $0$ and $1$, and let $H_1,\dots,H_{s+3}$ be cubic forms in the old coordinates.
As in \cref{loc:S08:upper} put
\[
C_j=-I_{X_1,2}H_j,\qquad B_j=-\frac{I_{X_b,1}(H_j+bC_j)}{b(b-1)},\qquad A_j=C_j-B_j,
\]
\[
Q_j=H_j+yC_j+(y^2-y)B_j,\qquad Q_y=y(y-1)(y-b).
\]
The new nodes are the points $(x,1)$ with $x\in X_1$ and $(x,b)$ with $x\in X_b$.
The transported differential of the new layer is the matrix of \cref{sec:app:PE1}.
Its rows are indexed by a new node and one of the $s+4$ equations $Q_1,\dots,Q_{s+3},Q_y$.
Its columns are of three kinds.
The point columns belong to the coordinates of the new nodes; the entry is the derivative of the equation with respect to the coordinate at the node.
The lower columns belong to an equation and one of the monomials $y,yx_i,y^2$; the entry in a row of the same equation is the value of the monomial at the node.
The transported columns belong to the monomials $q$ of degree at most two in the old coordinates; the entry in the row of $Q_y$ is $q$ and the entry in the row of $Q_j$ is $[A_jq]_{\le2}/b$, both taken at the node, where $[\,\cdot\,]_{\le2}$ is the part of degree at most two.
By the induction step of \cref{sec:app:PE1}, if this matrix is onto for one choice of $X_1$, $X_b$, $b$ and of the cubic forms, then $\mathcal P_{s,3}$ implies $\mathcal P_{s+1,3}$ over $k$.

Let $a,b,W\in k$ and put
\[
t=b(1+a)-1,\qquad K=\frac1{1-a}+\frac2a=\frac{2-a}{a(1-a)},\qquad D_i=\diag(1,z^i,1),\qquad u=f_1+f_2 .
\]

\begin{definition}\label{app:PE4:def1}
The layer with an appended coordinate consists of the two sets
\begin{equation}\label{eq:PE4:layers}
X_1=\{0\}\cup\{e_i,\ ae_i\}_{i\in I}\cup\{e_i+e_j\}_{i,j\in I,\ i\ne j},\qquad
X_b=\{e_i+te_{i+1}\}_{i\in\Z/r}\cup\{\varepsilon,\ e_\infty\},
\end{equation}
of the cubes $x_i^3$, $i\in I$, and of the three components of the vector
\begin{equation}\label{eq:PE4:H}
\mathbf H(x)=\sum_{i\in I}u_i\,x_i^2\sum_{j\in I,\ j\ne i}x_j+\Psi(x)\,f_3,
\qquad \Psi(x)=\sum_{i\in\Z/r}x_ix_{i+1}x_{i+2},
\end{equation}
with the directions
\[
u_i=D_iu=(1,z^i,0)^{\top}\quad(i\in\Z/r),\qquad u_\infty=W f_2=(0,W,0)^{\top}.
\]
\end{definition}

We index the polynomials of the cubes by the coordinate, so that $Q_i$ is the equation of $x_i^3$, and we write $\mathbf C$, $\mathbf B$, $\mathbf A$, $\mathbf Q$ for the vectors of the polynomials that belong to the three components of $\mathbf H$.
The points of the layer with $x_\infty=0$ are the points of the local squarefree construction of \cref{sec:app:PE3} for the cycle of length $r$, and $\mathbf H$ restricts to the vector of that construction when $x_\infty=0$.
The appended coordinate adds the nodes $e_\infty$, $ae_\infty$ and $e_i+e_\infty$ to the first layer and the node $e_\infty$ to the second.
The node $\varepsilon$ has the appended coordinate $0$, and $\Psi$ does not contain $x_\infty$.
The terms of $\mathbf H$ that contain $x_\infty$ are $W f_2\,x_\infty^2\sum_{j\ne\infty}x_j$ and $\sum_{i\ne\infty}u_ix_i^2x_\infty$.
So $W$ enters the second component only.

We call
\begin{equation}\label{eq:PE4:scalar}
a(a-1)(a-2)\,b(b-1)\,t(t-1)(1+t)(1+t-r)(t+1-a)\ne0
\end{equation}
the scalar conditions on the parameters $(a,b)$ and
\begin{equation}\label{eq:PE4:cyclic}
1-(-t)^r\ne0
\end{equation}
the cyclic condition.
In \eqref{eq:PE4:scalar} the integer $r$ is read in $k$, where it equals $-1$, so that $1+t-r=2+t$.
Since $\prod_{j=0}^{r-1}(1+tz^j)=1-(-t)^r$, the cyclic condition implies $1+tz\ne0$.
Put
\begin{equation}\label{eq:PE4:f}
f(v)=-\frac{t\bigl((1-b)+(t-b)v\bigr)}{b(b-1)(1+tv)}
\end{equation}
and
\begin{equation}\label{eq:PE4:c}
\begin{gathered}
c_1=\frac{1+t}{1+t-r}\Bigl(\frac{r(r-1)}{b}-r\,f(1)\Bigr),\qquad
c_3=-\frac{r\,(1+t)}{b(b-1)(1+t-r)},\qquad c=c_1f_1+c_3f_3,\\
\beta=\Bigl(f(1)-\frac{c_1}{1+t},\ f(z),\ -\frac{c_3}{1+t}\Bigr)^{\top},\qquad
\beta_i=D_i\beta\quad(i\in\Z/r),\qquad \beta_\infty=-c .
\end{gathered}
\end{equation}
We write $\beta_{(1)},\beta_{(2)},\beta_{(3)}$ for the components of $\beta$.

\begin{lemma}\label{app:PE4:lem1}
Assume \eqref{eq:PE4:scalar} and \eqref{eq:PE4:cyclic}.
\begin{enumerate}[label=(\roman*)]
\item The set $X_1$ is unisolvent for quadratics and the set $X_b$ is unisolvent for affine functions.
\item For every $i\in I$ one has $C_i=-(1+a)x_i^2+ax_i$ and $B_i=x_i/b$, and
\[
Q_i(x,1)=x_i(x_i-1)(x_i-a),\qquad Q_i(x,b)=x_i(x_i-1)(x_i-t).
\]
\item For the vector \eqref{eq:PE4:H} one has
\[
\mathbf C=-\sum_{i\in I}u_i\,x_i\sum_{j\ne i}x_j,\qquad
\mathbf B=c+\sum_{i\in I}\beta_ix_i ,
\]
with $c$ and the $\beta_i$ as in \eqref{eq:PE4:c}.
In particular $c$ and the $\beta_i$ with $i\in\Z/r$ do not depend on $W$, and they are the coefficients of the local squarefree construction for the cycle of length $r$.
\end{enumerate}
\end{lemma}

\begin{proof}
(i) Let $F$ be a polynomial of degree at most two that vanishes on $X_1$.
It has no constant term.
Its restriction to the axis of $x_i$ has degree at most two and vanishes at $0$, $1$ and $a$, which are distinct, so it is zero.
Hence $F$ is a combination of the products $x_ix_j$ with $i\ne j$, and its value at $e_i+e_j$ is the coefficient of $x_ix_j$.
So $F=0$.
The set $X_1$ has $1+2s+\binom s2$ points, which is the number of monomials of degree at most two.

Let $F=F_\emptyset+\sum_{i\in I}F_ix_i$ be an affine function that vanishes on $X_b$.
At the nodes $e_i+te_{i+1}$ this gives $F_i+tF_{i+1}=-F_\emptyset$ for all $i\in\Z/r$.
The matrix of this system is $1+tS$, with $S$ the cyclic shift, and its determinant is $1-(-t)^r\ne0$.
The constant vector with the entries $-F_\emptyset/(1+t)$ solves the system, so it is the solution.
At $\varepsilon$ we get $F_\emptyset\,(1+t-r)/(1+t)=0$, hence $F_\emptyset=0$ and $F_i=0$ for $i\in\Z/r$.
At $e_\infty$ we get $F_\infty=0$.
The set $X_b$ has $r+2=s+1$ points.

(ii) Each coordinate of a point of $X_1$ is $0$, $1$ or $a$, and $(1+a)\xi^2-a\xi$ agrees with $\xi^3$ at these three values.
This gives $C_i$ and the first factorization.
Each coordinate of a point of $X_b$ is $0$, $1$ or $t$, and $x_i^3+bC_i=x_i(x_i-1)(x_i-t)-(b-1)x_i$ because $(x_i-1)(x_i-t)=x_i^2-b(1+a)x_i+t$.
So $x_i^3+bC_i$ equals $-(b-1)x_i$ on $X_b$, which gives $B_i$ and the second factorization.

(iii) A point of $X_1$ has at most two nonzero coordinates, and a monomial of $\Psi$ has three distinct cyclic coordinates.
So $\Psi$ vanishes on $X_1$.
The form $\sum_iu_ix_i^2\sum_{j\ne i}x_j$ vanishes at $0$, $e_i$ and $ae_i$, and its value at $e_i+e_j$ is $u_i+u_j$.
The quadratic form $\sum_iu_ix_i\sum_{j\ne i}x_j$ has the same values on $X_1$.
This gives $\mathbf C$.

For $\mathbf B=c'+\sum_{i\in I}\beta'_ix_i$ we have to solve $\mathbf B=-(\mathbf H+b\mathbf C)/(b(b-1))$ on $X_b$.
At $e_\infty$ both $\mathbf H$ and $\mathbf C$ vanish, so $c'+\beta'_\infty=0$.
At $e_i+te_{i+1}$ the form $\Psi$ vanishes and $\mathbf H+b\mathbf C=t(u_i+tu_{i+1})-bt(u_i+u_{i+1})$, so
\[
c'+\beta'_i+t\beta'_{i+1}=-\frac{t\bigl((1-b)u_i+(t-b)u_{i+1}\bigr)}{b(b-1)}=D_i\bigl(f(1)(1+t),\ f(z)(1+tz),\ 0\bigr)^{\top}.
\]
At $\varepsilon$ we have $\Psi=r$ and $\mathbf H+b\mathbf C=(r-1)(1-b)\sum_{i\in\Z/r}u_i+rf_3$.
Since $\sum_iz^i=0$, the sum of the $u_i$ is $rf_1$, and
\[
c'+\sum_{i\in\Z/r}\beta'_i=\frac{r(r-1)}{b}\,f_1-\frac{r}{b(b-1)}\,f_3 .
\]
By (i) these equations have one solution.
We check that $c'=c$, $\beta'_i=\beta_i$ is a solution.
The three components of $c+\beta_i+t\beta_{i+1}=c+D_i(1+tD_1)\beta$ are $c_1+(1+t)\beta_{(1)}=(1+t)f(1)$, then $z^i(1+tz)f(z)$, then $c_3+(1+t)\beta_{(3)}=0$.
The three components of $c+\sum_i\beta_i$ are $c_1+r\beta_{(1)}=c_1(1+t-r)/(1+t)+rf(1)=r(r-1)/b$, then $0$, then $c_3(1+t-r)/(1+t)=-r/(b(b-1))$.
\end{proof}

\subsubsection{The residual matrix and the ratios}\label{sec:app:PE4:residual}

The coordinates of the new points are eliminated as in \cref{sec:app:PE3}.
We repeat the definitions, since the set of coordinates is now $I$.
Put
\[
g_y(\xi)=3\xi^2-2y(1+a)\xi+ya+\frac{y(y-1)}{b},\qquad
\Gamma(x,y)=\sum_{i\in I}u_i\,(x_i^2-yx_i).
\]
By \cref{app:PE4:lem1}(ii) the polynomial $g_1$ is the derivative of $\xi(\xi-1)(\xi-a)$ and $g_b$ is the derivative of $\xi(\xi-1)(\xi-t)$, so that
\begin{equation}\label{eq:PE4:gvalues}
g_1(0)=a,\quad g_1(1)=1-a,\quad g_1(a)=a(a-1),\qquad
g_b(0)=t,\quad g_b(1)=1-t,\quad g_b(t)=t(t-1).
\end{equation}
The derivatives of the equations at a point $(x,y)$ are, for $l\in I$,
\begin{gather}
\partial_lQ_i=0\ (l\ne i),\qquad \partial_iQ_i=g_y(x_i),\qquad \partial_yQ_i=C_i(x)+(2y-1)B_i(x),\notag\\
\partial_lQ_y=0,\qquad Q_y'(1)=1-b,\qquad Q_y'(b)=b(b-1),\notag\\
\partial_l\mathbf Q=u_l(2x_l-y)(\lvert x\rvert-x_l)+\Gamma(x,y)-u_l(x_l^2-yx_l)+y(y-1)\beta_l+\partial_l\Psi(x)\,f_3,\label{eq:PE4:dQ}\\
\partial_y\mathbf Q=\mathbf C(x)+(2y-1)\mathbf B(x).\notag
\end{gather}
In \eqref{eq:PE4:dQ} we used that the derivative of $\sum_iu_ix_i^2(\lvert x\rvert-x_i)$ with respect to $x_l$ is $2u_lx_l(\lvert x\rvert-x_l)+\sum_{i\ne l}u_ix_i^2$ and that the derivative of $\sum_iu_ix_i(\lvert x\rvert-x_i)$ is $u_l(\lvert x\rvert-x_l)+\sum_{i\ne l}u_ix_i$.
At each new node we define vectors of $k^3$ by
\begin{equation}\label{eq:PE4:R}
R_i=\frac{\partial_i\mathbf Q}{\partial_iQ_i}\quad(i\in I),\qquad
R_y=\frac{\partial_y\mathbf Q-\sum_{i\in I}R_i\,\partial_yQ_i}{Q_y'(y)},
\end{equation}
and
\begin{equation}\label{eq:PE4:T}
\begin{aligned}
T_0&=\frac1y\Bigl(\frac{\mathbf C-\mathbf B-\sum_{i\in I}R_i\,(C_i-B_i)}{b}-R_y\Bigr),\\
T_1&=\frac1y\Bigl(\frac{-\mathbf B-\sum_{i\in I}R_i\,(ax_i-B_i)}{b}-R_y\Bigr),\qquad
T_2=\frac1y\Bigl(-\frac cb-R_y\Bigr),
\end{aligned}
\end{equation}
where all polynomials are evaluated at the node.
We call $R_i$ the ratio of the coordinate $i$ at the node.
A coordinate $i$ is active at a node if $x_i\ne0$ there, and inactive otherwise.
Only the active coordinates contribute to the sums over $i$ in \eqref{eq:PE4:R} and \eqref{eq:PE4:T}, since $C_i$ and $B_i$ vanish at $x_i=0$.

The residual matrix of the layer has one row with entries in $k^3$, that is, three rows, for each new node.
Its columns are the following.
For each $i\in I$ and each $q\in\{1,y\}\cup\{x_j\}_{j\in I}$ there is a column $(Q_i,q)$ with the entry $q\,R_i$ at a node.
For each such $q$ there is a column $(Q_y,q)$ with the entry $q\,R_y$ and, for $m=1,2,3$, a column $(\mathbf Q_m,q)$ with the entry $q\,f_m$.
For each monomial $q$ of degree $d\le2$ in the old coordinates there is a transported column with the entry $q\,T_d$.
The matrix has $3(s^2+5s+4)/2$ rows and three more columns than rows.

\begin{lemma}\label{app:PE4:lem2}
Assume \eqref{eq:PE4:scalar} and \eqref{eq:PE4:cyclic}.
The transported differential of the layer with an appended coordinate is onto if and only if its residual matrix is onto.
\end{lemma}

\begin{proof}
The argument is that of \cref{sec:app:PE3}, and we repeat it.
Fix a new node $(x,y)$.
Its point columns vanish outside the $s+4$ rows of this node.
In the rows of the $Q_i$ and of $Q_y$ they form a triangular matrix with the diagonal entries $g_y(x_i)$ and $Q_y'(y)$.
These are nonzero by \eqref{eq:PE4:gvalues} and \eqref{eq:PE4:scalar}, because every coordinate of the node is $0$, $1$ or $a$ on the first layer and $0$, $1$ or $t$ on the second.
By \eqref{eq:PE4:R}, subtracting from the three rows of $\mathbf Q$ at the node the rows of the $Q_i$ multiplied by $R_i$ and the row of $Q_y$ multiplied by $R_y$ makes their entries in all point columns zero.
So the transported differential is onto if and only if the modified rows of $\mathbf Q$, restricted to the lower and the transported columns, are linearly independent.
In the lower column of an equation and of the monomial $yq$ the modified rows have the entry $yq\,f_m$, $-yq\,R_i$ or $-yq\,R_y$, according to the equation.
In the transported column of $q$ the entry is $\bigl([\mathbf Aq]_{\le2}-\sum_iR_i[A_iq]_{\le2}\bigr)/b-R_yq$.
Here $\mathbf A=\mathbf C-\mathbf B$ with $\mathbf C$ a quadratic form and $\mathbf B$ affine with the constant term $c$, and $A_i=-(1+a)x_i^2+(a-1/b)x_i$.
So $[\mathbf Aq]_{\le2}$ is $\mathbf C-\mathbf B$, $-q\mathbf B$ or $-qc$ when the degree of $q$ is $0$, $1$ or $2$, and $[A_iq]_{\le2}$ is $C_i-B_i$, $q(ax_i-B_i)$ or $0$.
The entry is therefore $y\,q\,T_d$.
Dividing the rows of each node by $y$, which is $1$ or $b$, and changing the signs of the columns of the equations $Q_i$ and $Q_y$ gives the residual matrix.
\end{proof}

The next lemma lists the ratios that are needed.
For a node $(x,y)$ put
\begin{equation}\label{eq:PE4:ellV}
\ell(x,y)=\frac2a-\frac{y\,\lvert x\rvert}{g_y(0)},\qquad
V(x,y)=\frac{\Gamma(x,y)-y(y-1)\,c}{g_y(0)} .
\end{equation}

\begin{lemma}\label{app:PE4:lem3}
Assume \eqref{eq:PE4:scalar} and \eqref{eq:PE4:cyclic}.
\begin{enumerate}[label=(\roman*)]
\item If the coordinate $l\in I$ is inactive at the node $(x,y)$, then
\[
R_l=\frac{\Gamma(x,y)-y\,\lvert x\rvert\,u_l+y(y-1)\beta_l+\partial_l\Psi(x)\,f_3}{g_y(0)} .
\]
In particular, at a node with $x_\infty=0$,
\[
R_\infty+\frac2a\,u_\infty=V(x,y)+\ell(x,y)\,W f_2 .
\]
\item At a node with $x_\infty=0$ the ratios $R_i$ with $i\in\Z/r$ and the vectors $R_y$, $T_0$, $T_1$, $T_2$ do not depend on $W$.
They are equal to the corresponding vectors of the local squarefree construction for the cycle of length $r$ at the node with the same cyclic coordinates.
\item At a node $(e_v+e_w,1)$ with $v,w\in I$, $v\ne w$, one has $R_l=u_l/(1-a)$ for $l\in\{v,w\}$ and
\[
R_l=\frac{-2u_l+\psi_{lvw}\,f_3}{a}\qquad(l\notin\{v,w\}),
\]
where $\psi_{lvw}$ is $1$ if $l,v,w$ are cyclic indices that are three consecutive residues in some order, and $0$ otherwise.
Moreover
\[
R_y=\frac1{1-b}\Bigl(-(u_v+u_w)+c+\beta_v+\beta_w+\frac{(1-1/b)(u_v+u_w)}{1-a}\Bigr),\qquad T_2=-\frac cb-R_y .
\]
\item At a node $(\xi e_\infty,y)$ on the axis of the appended coordinate, where $(\xi,y)$ is $(1,1)$, $(a,1)$ or $(1,b)$, one has
\[
R_\infty=-\frac{y(y-1)}{g_y(\xi)}\,c,\qquad
R_i=D_i\,\frac{-y\xi\,u+y(y-1)\beta}{g_y(0)}+\frac{\xi^2-y\xi}{g_y(0)}\,W f_2\quad(i\in\Z/r),
\]
and $\mathbf C=0$, $\mathbf B=(1-\xi)\,c$ there.
The vectors $R_\infty$, $R_y$, $T_0$, $T_1$, $T_2$ at these nodes are multiples of $c$, and they do not depend on $W$, on $z$ or on $r$ except through $c$.
\end{enumerate}
\end{lemma}

\begin{proof}
(i) Put $x_l=0$ in \eqref{eq:PE4:dQ} and divide by $\partial_lQ_l=g_y(0)$.
For $l=\infty$ we have $\partial_\infty\Psi=0$, $\beta_\infty=-c$ and $u_\infty=Wf_2$, which gives the second formula.

(ii) Let $x_\infty=0$.
Then $\Gamma$, $\lvert x\rvert$, $\Psi$ and its derivatives, $\mathbf C$ and $\mathbf B$ at the node involve the cyclic coordinates only, and by \cref{app:PE4:lem1}(iii) they are the quantities of the local squarefree construction.
So \eqref{eq:PE4:dQ} gives the same $R_i$ for $i\in\Z/r$.
The appended coordinate is inactive and does not contribute to the sums in \eqref{eq:PE4:R} and \eqref{eq:PE4:T}.

(iii) At this node $\lvert x\rvert=2$, $\Gamma=0$ and $y(y-1)=0$.
For an active $l$ every monomial of $\Psi$ that contains $x_l$ contains two further cyclic coordinates, one of which vanishes at the node, so $\partial_l\Psi=0$ and $\partial_l\mathbf Q=u_l$.
For an inactive $l$ we get $\partial_l\mathbf Q=-2u_l+\partial_l\Psi f_3$, and $\partial_l\Psi$ is the coefficient of $x_lx_vx_w$ in $\Psi$.
The denominators are $g_1(1)=1-a$ and $g_1(0)=a$.
For $R_y$ we use $\mathbf C=-(u_v+u_w)$, $\mathbf B=c+\beta_v+\beta_w$ and $C_l+B_l=-(1-1/b)$ at $x_l=1$.

(iv) At this node $\lvert x\rvert=\xi$, $\Gamma=(\xi^2-y\xi)Wf_2$ and all derivatives of $\Psi$ vanish.
For $l=\infty$ the first two terms of \eqref{eq:PE4:dQ} cancel against the third, and $\partial_\infty\mathbf Q=-y(y-1)c$.
For $l=i\in\Z/r$ we use (i) and $u_i=D_iu$, $\beta_i=D_i\beta$.
The values of $\mathbf C$ and $\mathbf B$ follow from \cref{app:PE4:lem1}(iii), since $\beta_\infty=-c$.
In \eqref{eq:PE4:R} and \eqref{eq:PE4:T} only the appended coordinate is active, so $R_y$ and the $T_d$ are combinations of $c$ and $R_\infty$ with coefficients that are rational functions of $a$, $b$.
\end{proof}

For $y=1$ the ratio $R_\infty$ in (iv) vanishes.
For the node $(e_\infty,b)$ it is $-b(b-1)c/(1-t)$.

\subsubsection{The pairs and the Schur complement}\label{sec:app:PE4:pairs}

Most rows of the residual matrix belong to the pair nodes $(e_v+e_w,1)$ of the first layer.
As in \cref{sec:app:PE3} they are eliminated against three columns for each pair.
There are now three kinds of pairs.
A pair $\{i,j\}$ of cyclic indices is special if $j-i$ is one of $\pm1,\pm2$ modulo $r$, and ordinary otherwise; there are $2r$ special pairs, since $r\ge5$.
A pair $\{i,\infty\}$ with $i\in\Z/r$ is called a cross pair.
The ordinary and the cross pairs are eliminated, and the special pairs are kept.

For $i\in I$ put $o_i=\frac2a\,u_i$, so that $o_i=\frac2aD_iu$ for $i\in\Z/r$ and $o_\infty=\frac{2W}{a}f_2$.
In characteristic two all $o_i$ vanish.
For $i\ne j$ in $I$ we replace the column $(Q_i,x_j)$ by the ordered column
\[
(i\to j)=(Q_i,x_j)+\sum_{m=1}^3(o_i)_m\,(\mathbf Q_m,x_j),
\]
whose entry at a node is $x_j\,(R_i+o_i)$.
For $q\in\{1,y\}$ we also replace $(Q_\infty,q)$ by
\begin{equation}\label{eq:PE4:gauge}
(Q_\infty,q)'=(Q_\infty,q)+\frac{2W}{a}\,(\mathbf Q_2,q),
\end{equation}
whose entry at a node is $q\,(R_\infty+o_\infty)$.
These are invertible operations on the columns, since the columns $(\mathbf Q_m,q)$ are kept, and they do not change the rank.
In characteristic two they change nothing.
The operation \eqref{eq:PE4:gauge} is needed in odd characteristic: at a pair node that does not contain $\infty$ the ratio $R_\infty$ is $-2Wf_2/a$, and without the correction the columns $(Q_\infty,1)$ and $(Q_\infty,y)$ would enter the elimination of every ordinary pair.

\begin{lemma}\label{app:PE4:lem4}
Assume \eqref{eq:PE4:scalar} and \eqref{eq:PE4:cyclic}.
At a pair node $(e_v+e_w,1)$ with $v\ne w$ in $I$ one has
\[
R_l+o_l=K\,u_l\quad(l\in\{v,w\}),\qquad R_l+o_l=\frac{\psi_{lvw}}{a}\,f_3\quad(l\notin\{v,w\}),
\]
with $\psi_{lvw}$ as in \cref{app:PE4:lem3}(iii).
In particular $R_l+o_l=0$ for every inactive $l$ if one of $v,w$ is $\infty$, and also if $l=\infty$.
\end{lemma}

\begin{proof}
This is \cref{app:PE4:lem3}(iii), together with $1/(1-a)+2/a=K$.
If $\infty\in\{v,w\}$ or $l=\infty$, then $l,v,w$ are not three cyclic indices, so $\psi_{lvw}=0$.
\end{proof}

For a pair $\{i,j\}$ the pivot columns are $(i\to j)$, $(j\to i)$ and the transported column of $x_ix_j$, and the pivot block $P_{ij}$ is the matrix of size three of their entries at the pair node $(e_i+e_j,1)$.
At a node $(x,y)$ with $x_\infty=0$ we use the quantities $\ell(x,y)$ and $V(x,y)$ of \eqref{eq:PE4:ellV}.
On the axis of the appended coordinate we use, for the three nodes $(\xi e_\infty,y)$ with $(\xi,y)\in\{(1,1),(a,1),(1,b)\}$,
\begin{equation}\label{eq:PE4:axis}
\Lambda_\infty(\xi,y)=\frac{-y\xi\,u+y(y-1)\beta}{g_y(0)},\qquad
L_\infty(\xi,y)=\Lambda_\infty(\xi,y)+\frac2a\,u,\qquad
J_\infty(\xi,y)=\frac{\xi^2-y\xi}{g_y(0)} .
\end{equation}
By \cref{app:PE4:lem3}(i) and (iv), for every cyclic $i$,
\begin{gather}
R_\infty+o_\infty=V(x,y)+\ell(x,y)\,Wf_2\quad\text{at a node }(x,y)\text{ with }x_\infty=0,\label{eq:PE4:inactive}\\
R_i+o_i=D_iL_\infty(\xi,y)+J_\infty(\xi,y)\,Wf_2\quad\text{at }(\xi e_\infty,y).\notag
\end{gather}

\begin{proposition}\label{app:PE4:prop1}
Assume \eqref{eq:PE4:scalar} and \eqref{eq:PE4:cyclic}, and let $W\ne0$.
Let $\mathcal E$ be the set of the ordinary pairs and of the cross pairs.
\begin{enumerate}[label=(\roman*)]
\item For an ordinary pair $\{i,j\}$ one has $\det P_{ij}=K^2(z^j-z^i)\,q_*$, where
\[
q_*=-\frac{c_3\,(a-1)}{b(1-b)(a+1)} .
\]
\item For a cross pair $\{i,\infty\}$ the columns of $P_{i\infty}$ are $KD_iu$, $KWf_2$ and the vector $T_2$ at $(e_i+e_\infty,1)$.
The first and the third component of this $T_2$ do not depend on $i$ or on $W$, the third one is
\begin{equation}\label{eq:PE4:qcross}
q_\times=-\frac{c_3}{b}-\frac{\beta_{(3)}}{1-b}=\frac{c_3\,(t+1-a)}{(1+t)(1-b)},
\end{equation}
and $\det P_{i\infty}=K^2Wq_\times$.
Both $q_*$ and $q_\times$ are nonzero.
\item The pivot columns of a pair in $\mathcal E$ vanish at the pair nodes of all other pairs in $\mathcal E$.
The ordered columns of the special pairs and their transported columns vanish at the pair nodes of all pairs in $\mathcal E$.
\item Let $Z$ be the Schur complement of the residual matrix with respect to the rows of the pair nodes of $\mathcal E$ and their pivot columns.
Then
\[
\rank(\text{residual matrix})=3\,\lvert\mathcal E\rvert+\rank Z,
\]
and the residual matrix is onto if and only if $Z$ is onto.
The matrix $Z$ has $15r+15$ rows and $15r+18$ columns.
\end{enumerate}
\end{proposition}

\begin{proof}
(i) By \cref{app:PE4:lem4} the first two columns of $P_{ij}$ are $Ku_i$ and $Ku_j$, whose third components vanish.
So $\det P_{ij}=K^2(z^j-z^i)(T_2)_3$.
The node has $x_\infty=0$, so by \cref{app:PE4:lem3}(ii) its vector $T_2$ is that of the local construction, and \cref{app:PE4:lem3}(iii) gives
\[
(T_2)_3=-\frac{c_3}{b}-\frac{c_3+2\beta_{(3)}}{1-b}=-c_3\,\frac{1+t-2b}{b(1-b)(1+t)}=-\frac{c_3(a-1)}{b(1-b)(a+1)},
\]
because $\beta_{(3)}=-c_3/(1+t)$, $1+t=b(1+a)$ and $1+t-2b=b(a-1)$.

(ii) By \cref{app:PE4:lem4} the first two columns are $Ku_i=KD_iu$ and $Ku_\infty=KWf_2$.
At $(e_i+e_\infty,1)$ we have $c+\beta_i+\beta_\infty=\beta_i$, so \cref{app:PE4:lem3}(iii) gives
\begin{equation}\label{eq:PE4:Rycross}
R_y=\frac1{1-b}\Bigl(-(D_iu+Wf_2)+D_i\beta+\frac{(1-1/b)(D_iu+Wf_2)}{1-a}\Bigr),
\end{equation}
and $T_2=-c/b-R_y$.
The first and third components of $D_iu$, $D_i\beta$ and $Wf_2$ do not depend on $i$ or on $W$, and the third components of $u$ and $f_2$ vanish.
This proves the first two assertions and $(T_2)_3=-c_3/b-\beta_{(3)}/(1-b)$.
The second expression in \eqref{eq:PE4:qcross} follows from $\beta_{(3)}=-c_3/(1+t)$ and $b-(1+t)(1-b)=b\bigl(1-(1+a)(1-b)\bigr)=b(t+1-a)$.
The third row of $P_{i\infty}$ is $(0,0,q_\times)$, and expanding along it gives
\[
\det P_{i\infty}=q_\times\det\begin{pmatrix}K&0\\ Kz^i&KW\end{pmatrix}=K^2Wq_\times .
\]
Finally $c_3\ne0$, since $r=-1$ in $k$ and $1+t\ne0$; and $a\ne-1$, since $1+t=b(1+a)\ne0$.
So $q_*\ne0$ and $q_\times\ne0$ by \eqref{eq:PE4:scalar}.

(iii) The transported column of $x_ix_j$ has the entry $x_ix_jT_2$, which vanishes at every node at which $i$ or $j$ is inactive.
So it vanishes at all pair nodes other than $(e_i+e_j,1)$.
The column $(i\to j)$ has the entry $x_j(R_i+o_i)$.
At a pair node $(e_v+e_w,1)$ with $\{v,w\}\ne\{i,j\}$ it vanishes unless $j\in\{v,w\}$, and then $i$ is inactive and the entry is $\psi_{ivw}f_3/a$ by \cref{app:PE4:lem4}.
This is zero if one of $i,v,w$ is $\infty$.
If $i,v,w$ are cyclic and $\psi_{ivw}=1$, then $i,v,w$ are three consecutive residues, and since $j\in\{v,w\}$ the pair $\{i,j\}$ is special and the pair $\{v,w\}$ is special too.
So the ordered columns of an ordinary or a cross pair vanish at the pair nodes of the other pairs in $\mathcal E$, and the ordered columns of a special pair vanish at the pair nodes of all pairs in $\mathcal E$.

(iv) By (i), (ii) and $a\ne2$ every $P_{ij}$ with $\{i,j\}\in\mathcal E$ is invertible: $K\ne0$, $W\ne0$, and the powers $z^i$, $i\in\Z/r$, are distinct.
By (iii) the pivot columns of $\mathcal E$, restricted to the rows of the pair nodes of $\mathcal E$, form a block diagonal matrix $P$ with these blocks.
Ordering the rows and the columns so that the residual matrix takes the form $\begin{pmatrix}P&T'\\ L'&W'\end{pmatrix}$, its rank is $\rank P+\rank(W'-L'P^{-1}T')$, and $Z=W'-L'P^{-1}T'$.
The rows of $Z$ belong to the $5r$ nodes $(e_i,1)$, $(ae_i,1)$, $(e_i+te_{i+1},b)$, $(e_i+e_{i+1},1)$, $(e_i+e_{i+2},1)$ with $i\in\Z/r$, and to the five nodes
\begin{equation}\label{eq:PE4:fixednodes}
(0,1),\qquad(\varepsilon,b),\qquad(e_\infty,1),\qquad(ae_\infty,1),\qquad(e_\infty,b),
\end{equation}
which gives $15r+15$ rows.
The columns of $Z$ are the following.
For each cyclic $i$ there are the $15$ columns $(Q_i,1)$, $(Q_i,x_i)$, $(Q_i,y)$, $(Q_y,x_i)$, $(\mathbf Q_m,x_i)$ for $m=1,2,3$, the transported columns of $x_i$ and $x_i^2$, and the three pivot columns of each of the special pairs $\{i,i+1\}$ and $\{i,i+2\}$.
In addition there are $18$ columns, which we number from $0$ to $17$:
\begin{equation}\label{eq:PE4:fixedcols}
\begin{array}{llll}
0\colon(Q_\infty,1)', & 1\colon(Q_\infty,x_\infty), & 2\colon(Q_\infty,y)', & 3\colon(Q_y,1),\\
4\colon(Q_y,x_\infty), & 5\colon(Q_y,y), & 6+3(m-1)\colon(\mathbf Q_m,1), & 7+3(m-1)\colon(\mathbf Q_m,x_\infty),\\
8+3(m-1)\colon(\mathbf Q_m,y), & 15\colon\text{transported }1, & 16\colon\text{transported }x_\infty, & 17\colon\text{transported }x_\infty^2,
\end{array}
\end{equation}
with $m=1,2,3$.
Every other column of the residual matrix is a pivot column of a pair in $\mathcal E$: the columns $(Q_i,x_j)$ with $i\ne j$ are the ordered columns, and the transported columns of $x_ix_j$ with $i\ne j$ are the third pivot columns.
This gives $15r+18$ columns.
The residual matrix has $3\lvert\mathcal E\rvert$ more rows than $Z$, so it is onto if and only if $Z$ is.
\end{proof}

We call the nodes \eqref{eq:PE4:fixednodes} the fixed nodes and the $18$ columns \eqref{eq:PE4:fixedcols} the fixed columns.
The other rows and columns of $Z$ are called moving.
The nodes of $Z$ with $x_\infty=0$ and the columns of $Z$ that do not involve $\infty$ are those of the Schur complement of the local squarefree construction for the cycle of length $r$, as it is formed in \cref{sec:app:PE3}.
We denote that Schur complement by $Z^{\mathrm{cyc}}$.
Its columns are the moving columns of $Z$ and the nine fixed columns with the numbers $3,5,6,8,9,11,12,14,15$, and its rows are those of all nodes of $Z$ except the last three of \eqref{eq:PE4:fixednodes}.
The next proposition compares $Z$ with $Z^{\mathrm{cyc}}$.

For the elimination of a cross pair we need its pivot block in a convenient form.
For a vector $\zeta$ indexed by the columns of $Z$, let $Y^{(i)}(\zeta)\in k^3$ be the value at the cross pair node $(e_i+e_\infty,1)$ of the combination of the columns of $Z$ with the coefficients $\zeta$.
Let $\hat\pi^{(i)}(\zeta)$, $\hat\phi^{(i)}(\zeta)$ and $\hat\omega^{(i)}(\zeta)$ be the coefficients of $(i\to\infty)$, of $(\infty\to i)$ and of the transported column of $x_ix_\infty$ in the solution $P_{i\infty}^{-1}Y^{(i)}(\zeta)$.
By \cref{app:PE4:prop1}(ii),
\begin{equation}\label{eq:PE4:crossinverse}
\hat\omega^{(i)}=\frac{Y^{(i)}_3}{q_\times},\qquad
\hat\pi^{(i)}=\frac{Y^{(i)}_1-(T_2)_1\,\hat\omega^{(i)}}{K},\qquad
\hat\phi^{(i)}=\frac{Y^{(i)}_2-Kz^i\,\hat\pi^{(i)}-(T_2)_2\,\hat\omega^{(i)}}{KW},
\end{equation}
where $T_2$ is taken at $(e_i+e_\infty,1)$.
These are linear forms in $\zeta$.

\begin{proposition}\label{app:PE4:prop2}
Assume \eqref{eq:PE4:scalar} and \eqref{eq:PE4:cyclic}, and let $W\ne0$.
Let $\zeta$ be a vector indexed by the columns of $Z$.
\begin{enumerate}[label=(\roman*)]
\item At a node $(x,y)$ of $Z$ with $x_\infty=0$,
\[
(Z\zeta)(x,y)=(Z^{\mathrm{cyc}}\zeta')(x,y)+\bigl(V(x,y)+\ell(x,y)\,Wf_2\bigr)\Bigl((\zeta_0+y\,\zeta_2)-\sum_{i\in\Z/r}x_i\,\hat\phi^{(i)}(\zeta)\Bigr),
\]
where $\zeta'$ is the restriction of $\zeta$ to the columns of $Z^{\mathrm{cyc}}$ and $\zeta_0,\zeta_2$ are the coordinates of $\zeta$ at the fixed columns $0$ and $2$.
\item At a node $(\xi e_\infty,y)$ on the axis of the appended coordinate, $(Z\zeta)(\xi e_\infty,y)$ is the value of the combination of the columns of $Z$ with the coefficients $\zeta$ at this node, minus
\[
\xi\sum_{i\in\Z/r}\bigl(D_iL_\infty(\xi,y)+J_\infty(\xi,y)\,Wf_2\bigr)\,\hat\pi^{(i)}(\zeta).
\]
\end{enumerate}
\end{proposition}

\begin{proof}
For $\zeta$ the vector $Z\zeta$ is the restriction to the nodes of $Z$ of $M(\zeta+\zeta^\sharp)$, where $M$ is the residual matrix after the column operations and $\zeta^\sharp$ is the unique combination of the pivot columns of $\mathcal E$ for which $M(\zeta+\zeta^\sharp)$ vanishes at the pair nodes of $\mathcal E$.
By \cref{app:PE4:prop1}(iii) the pivot columns of the other pairs vanish at the node $(e_i+e_j,1)$ of a pair $\{i,j\}\in\mathcal E$.
So the coefficients of $\zeta^\sharp$ at the pivot columns of $\{i,j\}$ are the negatives of the coordinates of $P_{ij}^{-1}$ applied to the value of $M\zeta$ at $(e_i+e_j,1)$, and $Z\zeta$ is $M\zeta$ minus the sum, over the pairs, of their pivot columns multiplied by these coordinates.

(i) Let $(x,y)$ be a node of $Z$ with $x_\infty=0$.
We compare the four contributions to $(M(\zeta+\zeta^\sharp))(x,y)$ with those in the cycle.
Firstly, the columns of $Z^{\mathrm{cyc}}$ have the same entries at $(x,y)$ as in the local construction, by \cref{app:PE4:lem3}(ii).
Among the other fixed columns, $(Q_\infty,x_\infty)$, $(Q_y,x_\infty)$, $(\mathbf Q_m,x_\infty)$ and the transported columns of $x_\infty$ and $x_\infty^2$ vanish at $(x,y)$, and $(Q_\infty,q)'$ has the entry $q(V+\ell Wf_2)$ by \eqref{eq:PE4:inactive}; the columns with the numbers $1,4,7,10,13,16,17$ belong to these, and the columns $9$ and $11$, that is $(\mathbf Q_2,1)$ and $(\mathbf Q_2,y)$, belong to $Z^{\mathrm{cyc}}$.
So the columns of $Z$ contribute the value at $(x,y)$ of the combination of the columns of $Z^{\mathrm{cyc}}$ with the coefficients $\zeta'$, and the term $(V+\ell Wf_2)(\zeta_0+y\zeta_2)$.
Secondly, consider an ordinary pair $\{i,j\}$.
Its pair node has $x_\infty=0$, so the values at it of the columns of $Z^{\mathrm{cyc}}$ and of its own pivot columns are those of the local construction.
The other fixed columns vanish at it: the columns that involve $x_\infty$ vanish because $x_\infty=0$, and $(Q_\infty,q)'$ has the entry $q(R_\infty+o_\infty)=0$ by \cref{app:PE4:lem4}.
So the coefficients of its pivot columns in $\zeta^\sharp$ are those of the local construction for $\zeta'$, and they enter $(x,y)$ with the entries of the local construction.
Thirdly, the special pairs are not eliminated.
These three contributions together give $(Z^{\mathrm{cyc}}\zeta')(x,y)$, plus the term with $\zeta_0,\zeta_2$.
Fourthly, consider a cross pair $\{i,\infty\}$.
Its pivot columns have the entries $x_\infty(R_i+o_i)=0$, $x_i(R_\infty+o_\infty)=x_i(V+\ell Wf_2)$ and $x_ix_\infty T_2=0$ at $(x,y)$.
So it contributes $-x_i(V+\ell Wf_2)\hat\phi^{(i)}(\zeta)$.

(ii) At $(\xi e_\infty,y)$ the pivot columns of an ordinary pair vanish, since both of its coordinates are inactive.
The pivot columns of a cross pair $\{i,\infty\}$ have the entries $\xi(R_i+o_i)$, $x_i(\cdots)=0$ and $x_ix_\infty T_2=0$, and $R_i+o_i$ is given by \eqref{eq:PE4:inactive}.
\end{proof}

In (i) the term $(Z^{\mathrm{cyc}}\zeta')(x,y)$ is a value of the Schur complement of the local construction, which is computed in \cref{sec:app:PE3}.
At the nodes of the special pairs $V=0$ and $\ell=0$, since $\lvert x\rvert=2$, $y=1$ and $\Gamma=0$ there.
So the rows of $Z$ at these nodes are those of $Z^{\mathrm{cyc}}$, and they vanish in the other fixed columns.
At the origin $V=0$ and $\ell=2/a$, and the origin has no active coordinate, so its row is that of $Z^{\mathrm{cyc}}$ plus $\frac{2W}{a}f_2(\zeta_0+\zeta_2)$.

\subsubsection{Mode coordinates and the cross pairs}\label{sec:app:PE4:laurent}

The appended coordinate is not moved by the cyclic group, so $Z$ is no longer a direct sum of blocks, one for each character.
We still use the coordinates adapted to the characters, as in \cref{sec:app:PE3}.
In these coordinates $Z$ is the direct sum of the blocks of the cycle plus terms that come from the cross pairs, and these terms move a character at most one step.

Let $\sigma$ be the shift of the cyclic coordinates, $(\sigma x)_{i+1}=x_i$ for $i\in\Z/r$ and $(\sigma x)_\infty=x_\infty$.
It permutes each of the five families of moving nodes and fixes the five fixed nodes.
Put $D(v)=\diag(1,v,1)$, $\Pi_0=\diag(1,0,1)$, $\Pi_{r-1}=\diag(0,1,0)$ and $\Pi_h=0$ for $1\le h\le r-2$, and let $\epsilon_h$ be $1$ if $h=0$ and $0$ otherwise.
For $0\le h\le r-1$ put $\lambda=z^h$.
Then $\sum_{i\in\Z/r}\lambda^iD_i=r\,\Pi_h$ and $\sum_i\lambda^i=r\,\epsilon_h$.

\begin{definition}\label{app:PE4:def2}
The mode coordinates of $Z$ are the following.
\begin{enumerate}[label=(\roman*)]
\item A moving column vector of mode $h$ is a vector $\zeta$ indexed by the columns of $Z$, given by $15$ scalars
\[
\alpha_0,\ \alpha_1,\ \alpha_2,\ \theta,\ \chi_1,\ \chi_2,\ \chi_3,\ \tau_1,\ \tau_2,\ \varsigma_1,\ \varsigma'_1,\ \omega_1,\ \varsigma_2,\ \varsigma'_2,\ \omega_2,
\]
numbered from $0$ to $14$ in this order.
Its coordinates at $(Q_i,1)$, $(Q_i,x_i)$, $(Q_i,y)$, $(Q_y,x_i)$ are $\lambda^i\alpha_0$, $\lambda^i\alpha_1$, $\lambda^i\alpha_2$, $\lambda^i\theta$, its coordinate at $(\mathbf Q_m,x_i)$ is $\lambda^iz^{d_mi}\chi_m$ with $(d_1,d_2,d_3)=(0,1,0)$, its coordinates at the transported columns of $x_i$ and $x_i^2$ are $\lambda^i\tau_1$ and $\lambda^i\tau_2$, and its coordinates at $(i\to i+\Delta)$, $(i+\Delta\to i)$ and at the transported column of $x_ix_{i+\Delta}$ are $\lambda^i\varsigma_\Delta$, $\lambda^i\varsigma'_\Delta$, $\lambda^i\omega_\Delta$, for $\Delta=1,2$.
Its coordinates at the fixed columns are zero.
We write $\chi=(\chi_1,\chi_2,\chi_3)^{\top}$.
\item A fixed column vector is a vector $g$ whose coordinates $g_0,\dots,g_{17}$ at the fixed columns \eqref{eq:PE4:fixedcols} are arbitrary and whose other coordinates are zero.
\item A function $\Omega$ on the moving nodes with values in $k^3$ is of mode $h$ if $\Omega(\sigma x,y)=\lambda D_1\Omega(x,y)$ for every moving node.
It is determined by its values at the five representatives
\begin{equation}\label{eq:PE4:reps}
(e_0,1),\qquad (ae_0,1),\qquad (e_0+te_1,b),\qquad (e_0+e_1,1),\qquad (e_0+e_2,1),
\end{equation}
which are $15$ numbers, numbered from $0$ to $14$: the three components at the first representative, then at the second, and so on.
\item The values of a function at the fixed nodes \eqref{eq:PE4:fixednodes} are $15$ numbers, numbered from $0$ to $14$ in the same way.
\end{enumerate}
\end{definition}

The moving column vectors of the modes $0,\dots,r-1$, with their $15$ scalars, and the fixed column vectors together give coordinates on the space of vectors indexed by the columns of $Z$.
Indeed the vectors $(\lambda^i)_{i\in\Z/r}$, for the $r$ values of $\lambda$, form a basis of $k^r$, and so do the vectors $(\lambda^iz^i)_i$.
In the same way every function on the moving nodes is the sum of unique functions of the modes $0,\dots,r-1$.
In these coordinates $Z$ becomes a matrix with $15r+15$ rows, indexed by a mode $h'$ and a number from $0$ to $14$ or by a fixed node and a component, and with $15r+18$ columns, indexed by a mode $h$ and a number from $0$ to $14$ or by a fixed column.
The change of coordinates is invertible, so the rank is the same.
We denote this matrix again by $Z$.
A row with the number $1$, $4$, $7$, $10$ or $13$ is called a second component row; it is the second component of the value at a representative or at a fixed node.

We recall what \cref{sec:app:PE3} proves about $Z^{\mathrm{cyc}}$, the Schur complement of the local construction for the cycle of length $r$, in these coordinates.
For a moving column vector $\zeta$ of mode $h$, the values of $Z^{\mathrm{cyc}}\zeta$ on the moving nodes form a function of mode $h$, and its values at $(0,1)$ and at $(\varepsilon,b)$ vanish outside the components in $M_h$, where $M_0=\{1,3\}$, $M_{r-1}=\{2\}$ and $M_h$ is empty otherwise.
The fixed columns $3$, $5$, $6$, $8$, $12$, $14$, $15$ are mapped in the same way into mode $0$, and the fixed columns $9$, $11$ into mode $r-1$.
The block of mode $h$ of $Z^{\mathrm{cyc}}$ is denoted by $Z^{\mathrm{cyc}}_h$.
It is square of size $15$ for $1\le h\le r-2$.
For $h=0$ it has the $15$ moving columns of mode $0$ and the fixed columns $3,5,6,8,12,14,15$, and its rows are the $15$ moving rows of mode $0$ and the fixed rows $0,2,3,5$.
For $h=r-1$ it has the moving columns of mode $r-1$ and the fixed columns $9,11$, and the moving rows of mode $r-1$ and the fixed rows $1,4$.
Its entries are given in closed form in \cref{sec:app:PE3}.

\Cref{tab:PE4:nodes} lists the quantities of \eqref{eq:PE4:ellV} at the moving representatives and at $(\varepsilon,b)$, together with $\langle x\rangle_q=\sum_{i\in\Z/r}q^ix_i$.
They follow from \cref{tab:PE4:nodesraw}: for $(ae_0,1)$ one has $\Gamma=(a^2-a)u$, and for $(e_0+te_1,b)$ one has $\Gamma=(1-b)u+(t^2-bt)D_1u$.

\begin{table}[ht]
\centering
\small
\begin{tabular}{@{}lcccc@{}}
\toprule
node & $\lvert x\rvert$ & $g_y(0)$ & $\Gamma(x,y)$ & $y(y-1)$\\
\midrule
$(e_0,1)$ & $1$ & $a$ & $0$ & $0$\\
$(ae_0,1)$ & $a$ & $a$ & $(a^2-a)u$ & $0$\\
$(e_0+te_1,b)$ & $1+t$ & $t$ & $(1-b)u+(t^2-bt)D_1u$ & $b(b-1)$\\
$(e_0+e_\Delta,1)$ & $2$ & $a$ & $0$ & $0$\\
$(\varepsilon,b)$ & $r$ & $t$ & $r(1-b)f_1$ & $b(b-1)$\\
\bottomrule
\end{tabular}
\caption{Data of the nodes with $x_\infty=0$ that enter \eqref{eq:PE4:ellV}.}\label{tab:PE4:nodesraw}
\end{table}

\begin{table}[ht]
\centering
\small
\begin{tabular}{@{}lccc@{}}
\toprule
node & $\ell$ & $V$ & $\langle x\rangle_q$\\
\midrule
$(e_0,1)$ & $1/a$ & $0$ & $1$\\
$(ae_0,1)$ & $2/a-1$ & $(a-1)u$ & $a$\\
$(e_0+te_1,b)$ & $\ell_3=2/a-b(1+t)/t$ & $V_3$ & $1+tq$\\
$(e_0+e_\Delta,1)$ & $0$ & $0$ & $1+q^\Delta$\\
$(\varepsilon,b)$ & $\ell_\varepsilon=2/a-br/t$ & $V_\varepsilon=\bigl(r(1-b)f_1-b(b-1)c\bigr)/t$ & $\sum_iq^i$\\
\bottomrule
\end{tabular}
\caption{The quantities $\ell$, $V$ of \eqref{eq:PE4:ellV} and $\langle x\rangle_q$ at the moving representatives and at $(\varepsilon,b)$, with $V_3=\bigl((1-b)u+(t^2-bt)D_1u-b(b-1)c\bigr)/t$.}\label{tab:PE4:nodes}
\end{table}

We now express the cross pairs in mode coordinates.
For $v,W\in k$ put $v_R=u/(1-a)$ and
\begin{equation}\label{eq:PE4:crossnode}
\begin{aligned}
R_\times(v,W)&=\frac1{1-b}\Bigl(-\bigl(D(v)u+Wf_2\bigr)+D(v)\beta+\frac{(1-1/b)\bigl(D(v)u+Wf_2\bigr)}{1-a}\Bigr),\\
T_{\times,0}(v,W)&=\frac1b\Bigl(-\bigl(D(v)u+Wf_2\bigr)-D(v)\beta+\frac{(1+1/b)\bigl(D(v)u+Wf_2\bigr)}{1-a}\Bigr)-R_\times(v,W),\\
T_{\times,1}(v,W)&=\frac1b\Bigl(-D(v)\beta-\frac{(a-1/b)\bigl(D(v)u+Wf_2\bigr)}{1-a}\Bigr)-R_\times(v,W),\\
T_{\times,2}(v,W)&=-\frac cb-R_\times(v,W).
\end{aligned}
\end{equation}
For a moving column vector $\zeta$ of mode $h$ and for a fixed column vector $g$ put
\begin{equation}\label{eq:PE4:Ymoving}
\begin{aligned}
Y_h(v,W)\zeta={}&D(v)\Bigl(Ku-\frac{2r}{a}\,\Pi_hu\Bigr)(\alpha_0+\alpha_2)+D(v)\,v_R\,\alpha_1+R_\times(v,W)\,\theta+D(v)\,\chi\\
&+T_{\times,1}(v,W)\,\tau_1+T_{\times,2}(v,W)\,\tau_2,
\end{aligned}
\end{equation}
\begin{equation}\label{eq:PE4:Yfixed}
\begin{aligned}
Y_\times(v,W)g={}&KWf_2\,(g_0+g_2)+\frac{W}{1-a}\,f_2\,g_1+R_\times(v,W)\,(g_3+g_4+g_5)\\
&+\sum_{m=1}^3f_m\,(g_{3m+3}+g_{3m+4}+g_{3m+5})\\
&+T_{\times,0}(v,W)\,g_{15}+T_{\times,1}(v,W)\,g_{16}+T_{\times,2}(v,W)\,g_{17}.
\end{aligned}
\end{equation}

\begin{lemma}\label{app:PE4:lem5}
Assume \eqref{eq:PE4:scalar} and \eqref{eq:PE4:cyclic}, and let $W\ne0$ and $i\in\Z/r$.
\begin{enumerate}[label=(\roman*)]
\item At the cross pair node $(e_i+e_\infty,1)$ one has $R_y=R_\times(z^i,W)$ and $T_d=T_{\times,d}(z^i,W)$ for $d=0,1,2$.
\item For a moving column vector $\zeta$ of mode $h$ one has $Y^{(i)}(\zeta)=\lambda^i\,Y_h(z^i,W)\zeta$, and for a fixed column vector $g$ one has $Y^{(i)}(g)=Y_\times(z^i,W)g$.
\item Let $\tilde Y(v,W)$ denote $Y_h(v,W)\zeta$ or $Y_\times(v,W)g$.
Its first and third components and the first and third components of $T_{\times,2}(v,W)$ do not depend on $v$ or on $W$, and $(T_{\times,2})_3=q_\times$.
The second components of $\tilde Y$ and of $T_{\times,2}$ have the form $A_0+A_1v+A_2W$ with $A_0,A_1,A_2$ independent of $v$ and $W$, and $A_0=0$ for $T_{\times,2}$ and for $Y_h\zeta$.
\item Put
\[
\hat\omega=\frac{\tilde Y_3}{q_\times},\qquad \hat\pi=\frac{\tilde Y_1-(T_{\times,2})_1\,\hat\omega}{K},\qquad
N(v,W)=\tilde Y_2(v,W)-Kv\,\hat\pi-(T_{\times,2}(v,W))_2\,\hat\omega ,
\]
and
\[
\hat\alpha=\frac{N(1,0)-N(0,0)}{K},\qquad \hat\beta=\frac{N(0,1)-N(0,0)}{K},\qquad \hat\gamma=\frac{N(0,0)}{K}.
\]
These are linear forms in $\zeta$, respectively in $g$, that do not depend on $i$ or on $W$.
We write $\hat\omega_h,\hat\pi_h,\hat\alpha_h,\hat\beta_h$ for the forms of $Y_h\zeta$ and $\hat\omega_\times,\hat\pi_\times,\hat\alpha_\times,\hat\beta_\times,\hat\gamma_\times$ for those of $Y_\times g$.
Then $\hat\gamma_h=0$, $\hat\gamma_\times g=(g_9+g_{10}+g_{11})/K$, and
\begin{gather*}
\hat\omega^{(i)}(\zeta)=\lambda^i\hat\omega_h\zeta,\qquad \hat\pi^{(i)}(\zeta)=\lambda^i\hat\pi_h\zeta,\qquad \hat\phi^{(i)}(\zeta)=\lambda^i\bigl(z^i\hat\alpha_hW^{-1}+\hat\beta_h\bigr)\zeta,\\
\hat\omega^{(i)}(g)=\hat\omega_\times g,\qquad \hat\pi^{(i)}(g)=\hat\pi_\times g,\qquad \hat\phi^{(i)}(g)=\bigl(z^i\hat\alpha_\times W^{-1}+\hat\beta_\times+\hat\gamma_\times W^{-1}\bigr)g .
\end{gather*}
\item The forms $\hat\omega_h,\hat\pi_h,\hat\alpha_h,\hat\beta_h$ depend on $h$ only through $\Pi_h$.
In characteristic two they do not depend on $h$.
\end{enumerate}
\end{lemma}

\begin{proof}
(i) At $(e_i+e_\infty,1)$ the active coordinates are $i$ and $\infty$, with $x_i=x_\infty=1$, and the ratios are $R_i=D_iv_R$ and $R_\infty=Wf_2/(1-a)$ by \cref{app:PE4:lem3}(iii).
Further $\mathbf C=-(D_iu+Wf_2)$ and $\mathbf B=c+\beta_i+\beta_\infty=D_i\beta$.
At $x_l=1$ we have $C_l+B_l=-(1-1/b)$, $C_l-B_l=-(1+1/b)$ and $ax_l-B_l=a-1/b$.
Inserting these values in \eqref{eq:PE4:R} and \eqref{eq:PE4:T}, with $y=1$ and $D_i=D(z^i)$, gives the four formulas \eqref{eq:PE4:crossnode}.

(ii) We evaluate the columns at $(e_i+e_\infty,1)$.
Among the coordinates $j\in\Z/r$ only $j=i$ is active, and for $j\ne i$ the ratio is $R_j=-2D_ju/a$ by \cref{app:PE4:lem3}(iii), since $\psi_{ji\infty}=0$.
So the column $(Q_j,1)$ with the coefficients $\lambda^j\alpha_0$ contributes
\[
\Bigl(\lambda^iD_iv_R-\frac2a\sum_{j\ne i}\lambda^jD_ju\Bigr)\alpha_0
=\Bigl(\lambda^iD_i\bigl(v_R+\tfrac2au\bigr)-\frac{2r}{a}\,\Pi_hu\Bigr)\alpha_0
=\lambda^iD_i\Bigl(Ku-\frac{2r}{a}\,\Pi_hu\Bigr)\alpha_0 .
\]
In the last step we used $\Pi_hu=\lambda^iD_i\Pi_hu$, which holds for $h=0$ because $\lambda=1$ and $D_i\Pi_0=\Pi_0$, and for $h=r-1$ because $\lambda^{-i}=z^i$ and $D_i\Pi_{r-1}=z^i\Pi_{r-1}$.
The columns $(Q_j,y)$ contribute the same with $\alpha_2$, since $y=1$.
The columns $(Q_j,x_j)$, $(Q_y,x_j)$, $(\mathbf Q_m,x_j)$ and the transported columns of $x_j$, $x_j^2$ vanish unless $j=i$, and they contribute $\lambda^iD_iv_R\alpha_1$, $\lambda^iR_y\theta$, $\lambda^iD_i\chi$, $\lambda^iT_1\tau_1$ and $\lambda^iT_2\tau_2$.
The ordered columns of the special pairs vanish by \cref{app:PE4:lem4}, since the inactive coordinate has $R+o=0$ at a cross pair node, and their transported columns vanish because two cyclic coordinates would have to be active.
This proves the first statement.
For a fixed column vector the columns are evaluated in the same way, with $x_\infty=y=1$, $R_\infty+o_\infty=KWf_2$ and $R_\infty=Wf_2/(1-a)$.

(iii) The first and the third components of $D(v)$, $u$, $\beta$, $c$ and of $Wf_2$ do not depend on $v$ or $W$, and the second components are $v$, $1$, $f(z)$, $0$ and $W$ times constants.
So the first and third components of \eqref{eq:PE4:crossnode}, \eqref{eq:PE4:Ymoving} and \eqref{eq:PE4:Yfixed} are constant, and the second components are affine in $(v,W)$ without a term $vW$.
The value $(T_{\times,2})_3=q_\times$ is \cref{app:PE4:prop1}(ii).
At $v=W=0$ the second components of $D(v)u$, $D(v)\beta$, $D(v)\chi$, $Wf_2$ and $c$ vanish, so the second components of $R_\times$, $T_{\times,1}$, $T_{\times,2}$ and of $Y_h\zeta$ vanish there.

(iv) The coefficients of \eqref{eq:PE4:crossinverse} for $Y^{(i)}=\lambda^i\tilde Y(z^i,W)$, respectively $Y^{(i)}=\tilde Y(z^i,W)$, are $\lambda^i\hat\omega$ and $\lambda^i\hat\pi$, respectively $\hat\omega$ and $\hat\pi$, by (iii); they do not depend on $v=z^i$ or on $W$.
The numerator of $\hat\phi^{(i)}$ in \eqref{eq:PE4:crossinverse} is $\lambda^iN(z^i,W)$, respectively $N(z^i,W)$.
By (iii) the function $N$ is affine in $(v,W)$ without a term $vW$, so
\[
N(v,W)=N(0,0)+v\bigl(N(1,0)-N(0,0)\bigr)+W\bigl(N(0,1)-N(0,0)\bigr)=K\bigl(\hat\gamma+v\hat\alpha+W\hat\beta\bigr),
\]
and dividing by $KW$ gives the formulas for $\hat\phi^{(i)}$.
For $Y_h\zeta$ we have $N(0,0)=0$ by (iii).
For $Y_\times g$ the only term of $\tilde Y_2(0,0)$ is $g_9+g_{10}+g_{11}$, from the columns of $\mathbf Q_2$, and $(T_{\times,2}(0,0))_2=0$.

(v) The mode enters \eqref{eq:PE4:Ymoving} only through $\Pi_h$, and in characteristic two the term with $\Pi_h$ vanishes.
\end{proof}

\subsubsection{The character shifts}\label{sec:app:PE4:shifts}

We can now write down every entry of $Z$ in mode coordinates.
The proposition says that, apart from the blocks of the cycle, there are three kinds of terms.
The terms without $W$ keep the mode, the terms with $W$ lower it by one and the terms with $W^{-1}$ raise it by one.
At the representatives $(e_0,1)$ and $(e_0+e_\Delta,1)$ the quantity $V$ vanishes, and at $(e_0+e_\Delta,1)$ also $\ell$ vanishes, so only a few rows are affected.

For a representative $(x,y)$ in \eqref{eq:PE4:reps} we write $\ell$, $V$ and $\langle x\rangle_q$ for its entries in \cref{tab:PE4:nodes}.
On the axis of the appended coordinate we use \eqref{eq:PE4:axis} and the following values at the node $(\xi e_\infty,y)$, obtained from \eqref{eq:PE4:R} and \eqref{eq:PE4:T} with the single active coordinate $\infty$, $\mathbf C=0$ and $\mathbf B=(1-\xi)c$:
\begin{equation}\label{eq:PE4:axisRT}
\begin{gathered}
R^{\infty}_\infty=-\frac{y(y-1)}{g_y(\xi)}\,c,\qquad
R^{\infty}_y=\frac{(2y-1)(1-\xi)c-R^{\infty}_\infty\bigl(C_\infty+(2y-1)B_\infty\bigr)}{Q_y'(y)},\\
T^{\infty}_0=\frac1y\Bigl(\frac{-(1-\xi)c-R^{\infty}_\infty(C_\infty-B_\infty)}{b}-R^{\infty}_y\Bigr),\qquad
T^{\infty}_1=\frac1y\Bigl(\frac{-(1-\xi)c-R^{\infty}_\infty(a\xi-B_\infty)}{b}-R^{\infty}_y\Bigr),\\
T^{\infty}_2=\frac1y\Bigl(-\frac cb-R^{\infty}_y\Bigr),
\end{gathered}
\end{equation}
where $C_\infty=-(1+a)\xi^2+a\xi$ and $B_\infty=\xi/b$.
The values of $\Lambda_\infty$, $L_\infty$, $J_\infty$ are
\[
\begin{array}{llll}
(e_\infty,1)\colon & \Lambda_\infty=-u/a, & L_\infty=u/a, & J_\infty=0,\\
(ae_\infty,1)\colon & \Lambda_\infty=-u, & L_\infty=(2/a-1)\,u, & J_\infty=a-1,\\
(e_\infty,b)\colon & \Lambda_\infty=\bigl(-bu+b(b-1)\beta\bigr)/t, & L_\infty=\Lambda_\infty+2u/a, & J_\infty=(1-b)/t.
\end{array}
\]

\begin{proposition}\label{app:PE4:prop3}
Assume \eqref{eq:PE4:scalar} and \eqref{eq:PE4:cyclic}, and let $W\ne0$.
\begin{enumerate}[label=(\roman*)]
\item Let $\zeta$ be a moving column vector of mode $h$, and put $\lambda=z^h$.
On the moving nodes, $Z\zeta-Z^{\mathrm{cyc}}\zeta$ is the sum of three functions: the function of mode $h$ whose value at a representative $(x,y)$ is
\[
-\bigl(\ell\,\langle x\rangle_{\lambda z}\,f_2\,\hat\alpha_h+\langle x\rangle_\lambda\,V\,\hat\beta_h\bigr)\zeta,
\]
$W$ times the function of mode $h-1$ with the values $-\ell\,\langle x\rangle_\lambda\,f_2\,\hat\beta_h\zeta$, and $W^{-1}$ times the function of mode $h+1$ with the values $-\langle x\rangle_{\lambda z}\,V\,\hat\alpha_h\zeta$.
At the fixed nodes, $Z\zeta-Z^{\mathrm{cyc}}\zeta$ vanishes at $(0,1)$, it is
\[
-r\,\bigl(V_\varepsilon+\ell_\varepsilon Wf_2\bigr)\bigl(\epsilon_h\,\hat\beta_h+\epsilon_{h+1}\,\hat\alpha_hW^{-1}\bigr)\zeta
\]
at $(\varepsilon,b)$, where $\epsilon_{h+1}=1$ if $h=r-1$ and $0$ otherwise, and it is
\[
r\bigl(\Pi_h\Lambda_\infty+\epsilon_hJ_\infty Wf_2\bigr)(\alpha_0+y\,\alpha_2)-\xi\,r\bigl(\Pi_hL_\infty+\epsilon_hJ_\infty Wf_2\bigr)\hat\pi_h\zeta
\]
at $(\xi e_\infty,y)$; here $Z^{\mathrm{cyc}}\zeta$ is taken to be zero at the nodes on the axis.
\item Let $g$ be a fixed column vector, and let $g'$ be its restriction to the fixed columns of $Z^{\mathrm{cyc}}$.
On the moving nodes, $Zg-Z^{\mathrm{cyc}}g'$ is the sum of the following functions: the function of mode $0$ with the values
\[
V\,(g_0+y\,g_2)-\bigl(\ell\,\langle x\rangle_z\,f_2\,\hat\alpha_\times+\langle x\rangle_1\,V\,\hat\beta_\times\bigr)g-W^{-1}\langle x\rangle_1\,V\,\hat\gamma_\times g,
\]
$W^{-1}$ times the function of mode $1$ with the values $-\langle x\rangle_z\,V\,\hat\alpha_\times g$, and the function of mode $r-1$ with the values
\[
-\ell\,\langle x\rangle_1\,f_2\,\hat\gamma_\times g+W\,\ell\,f_2\bigl((g_0+y\,g_2)-\langle x\rangle_1\,\hat\beta_\times g\bigr).
\]
At the fixed nodes, $Zg-Z^{\mathrm{cyc}}g'$ is
\[
\frac{2W}{a}\,f_2\,(g_0+g_2)\quad\text{at }(0,1),\qquad
\bigl(V_\varepsilon+\ell_\varepsilon Wf_2\bigr)\bigl((g_0+b\,g_2)-r\,(\hat\beta_\times+\hat\gamma_\times W^{-1})g\bigr)\quad\text{at }(\varepsilon,b),
\]
and at $(\xi e_\infty,y)$
\begin{multline*}
R^{\infty}_\infty(g_0+\xi g_1+yg_2)+\frac{2W}{a}f_2\,(g_0+yg_2)+R^{\infty}_y(g_3+\xi g_4+yg_5)+\sum_{m=1}^3f_m\,(g_{3m+3}+\xi g_{3m+4}+yg_{3m+5})\\
+T^{\infty}_0g_{15}+\xi T^{\infty}_1g_{16}+\xi^2T^{\infty}_2g_{17}-\xi r\bigl(\Pi_0L_\infty+J_\infty Wf_2\bigr)\hat\pi_\times g .
\end{multline*}
\item Consequently every entry of $Z$ in mode coordinates is of the form $A_{-1}W^{-1}+A_0+A_1W$ with $A_{-1},A_0,A_1$ independent of $W$.
\end{enumerate}
\end{proposition}

\begin{proof}
(i) On the moving nodes we use \cref{app:PE4:prop2}(i) with $\zeta_0=\zeta_2=0$ and \cref{app:PE4:lem5}(iv).
At a node $(x,y)$ with $x_\infty=0$ the difference $Z\zeta-Z^{\mathrm{cyc}}\zeta$ is
\[
-\bigl(V(x,y)+\ell(x,y)Wf_2\bigr)\sum_ix_i\lambda^i\bigl(z^i\hat\alpha_hW^{-1}+\hat\beta_h\bigr)\zeta
=-\bigl(V+\ell Wf_2\bigr)\bigl(\langle x\rangle_{\lambda z}\hat\alpha_hW^{-1}+\langle x\rangle_\lambda\hat\beta_h\bigr)\zeta .
\]
Let $(x,y)$ be a representative and $j\in\Z/r$.
At the node $(\sigma^jx,y)$ we have $\langle\sigma^jx\rangle_q=q^j\langle x\rangle_q$, $\ell(\sigma^jx,y)=\ell(x,y)$ and $V(\sigma^jx,y)=D_jV(x,y)$, because $\Gamma(\sigma^jx,y)=D_j\Gamma(x,y)$ and $D_jc=c$.
Also $f_2=z^{-j}D_jf_2$.
So the difference at $(\sigma^jx,y)$ is the sum of the four terms
\begin{gather*}
-(\lambda z)^jD_j\,\langle x\rangle_{\lambda z}V\hat\alpha_h\zeta\,W^{-1},\qquad
-\lambda^jD_j\,\langle x\rangle_\lambda V\hat\beta_h\zeta,\\
-\lambda^jD_j\,\ell\langle x\rangle_{\lambda z}f_2\hat\alpha_h\zeta,\qquad
-(\lambda z^{-1})^jD_j\,\ell\langle x\rangle_\lambda f_2\hat\beta_h\zeta\,W .
\end{gather*}
A function whose value at $(\sigma^jx,y)$ is $\mu^jD_j$ times its value at $(x,y)$ is of the mode of $\mu$.
This gives the three functions of the statement.
At $(0,1)$ there is no active coordinate.
At $(\varepsilon,b)$ we have $\langle\varepsilon\rangle_\lambda=r\epsilon_h$ and $\langle\varepsilon\rangle_{\lambda z}=r\epsilon_{h+1}$.
At $(\xi e_\infty,y)$ we use \cref{app:PE4:prop2}(ii).
The columns of $\zeta$ that do not vanish there are $(Q_j,1)$ and $(Q_j,y)$, with the ratios $R_j=D_j\Lambda_\infty+J_\infty Wf_2$ of \cref{app:PE4:lem3}(iv), and they give $\sum_j\lambda^jR_j(\alpha_0+y\alpha_2)=r(\Pi_h\Lambda_\infty+\epsilon_hJ_\infty Wf_2)(\alpha_0+y\alpha_2)$.
The correction is $\xi\sum_j(D_jL_\infty+J_\infty Wf_2)\lambda^j\hat\pi_h\zeta$, which gives the second term.

(ii) On the moving nodes we use \cref{app:PE4:prop2}(i) with the forms of \cref{app:PE4:lem5}(iv) for fixed inputs.
At $(\sigma^jx,y)$ the difference is
\[
\bigl(D_jV+\ell Wf_2\bigr)\Bigl((g_0+yg_2)-z^j\langle x\rangle_z\hat\alpha_\times gW^{-1}-\langle x\rangle_1\bigl(\hat\beta_\times+\hat\gamma_\times W^{-1}\bigr)g\Bigr).
\]
We expand and use $f_2=z^{-j}D_jf_2$ as before.
The terms with $D_jV$ are of mode $0$, except the term with $z^jD_j$, which is of mode $1$.
The terms with $\ell Wf_2$ are $z^{-j}D_j$ times a constant vector, which is of mode $r-1$, except the term with $z^j\cdot z^{-j}D_j=D_j$, which is of mode $0$.
This gives the functions of the statement.
At $(0,1)$ the only new entries are those of $(Q_\infty,q)'$, which are $q\,o_\infty$, since $V=0$ and $\ell=2/a$ there.
At $(\varepsilon,b)$ we have $\langle\varepsilon\rangle_1=r$ and $\langle\varepsilon\rangle_z=\sum_iz^i=0$.
At $(\xi e_\infty,y)$ the direct entries of the fixed columns are $R_\infty+o_\infty$ for $(Q_\infty,1)'$, $\xi R_\infty$ for $(Q_\infty,x_\infty)$, $y(R_\infty+o_\infty)$ for $(Q_\infty,y)'$, $qR_y$ and $qf_m$ for the columns of $Q_y$ and $\mathbf Q_m$ with $q\in\{1,x_\infty,y\}$, and $T_0$, $\xi T_1$, $\xi^2T_2$ for the transported columns; the ratio $R_\infty$ is $R^{\infty}_\infty$ by \cref{app:PE4:lem3}(iv).
The correction is that of \cref{app:PE4:prop2}(ii), with $\sum_jD_j=r\Pi_0$.

(iii) The blocks $Z^{\mathrm{cyc}}_h$ do not involve $W$, and the forms $\hat\pi$, $\hat\alpha$, $\hat\beta$, $\hat\gamma$ do not involve $W$ by \cref{app:PE4:lem5}(iv).
In (i) and (ii) every term has one of the factors $W^{-1}$, $1$, $W$.
\end{proof}

The proposition gives the exact character-shift formulas.
The term with $W$ in (i) lies in the second component rows of the first three representatives, and its three rows are proportional: their values are $-\ell\langle x\rangle_\lambda$ times the same form $\hat\beta_h\zeta$.
The term with $W^{-1}$ in (i) lies in the rows of the representatives $(ae_0,1)$ and $(e_0+te_1,b)$, where $V\ne0$.
In characteristic two the forms of \cref{app:PE4:lem5} are the same for all modes, and $o_\infty=0$, so that the terms $\frac{2W}{a}f_2(\cdots)$ in (ii) vanish.

\subsubsection{Separation of the leading blocks}\label{sec:app:PE4:leading}

By \cref{app:PE4:prop3} the matrix $Z$ is a Laurent polynomial in $W$ with the exponents $-1$, $0$ and $1$.
We now make it a polynomial in $W^{-1}$ by multiplying some rows by $W^{-1}$.
Before that we clear the positive powers from as many rows as possible, so that few rows need to be multiplied.
At $W^{-1}=0$ the result splits into blocks, and the rank of $Z$ is then governed by these blocks and by the terms of first order in $W^{-1}$.

We write a row of $Z$ in mode coordinates as $(h',k)$, with a mode $h'$ and a number $0\le k\le14$, or as a fixed row with a number $0\le k\le14$.
For $0\le h'\le r-2$ put $\mu=z^{h'+1}$, and let $\ell_3=2/a-b(1+t)/t$ be the value of $\ell$ at $(e_0+te_1,b)$.
We perform the following operations.
\begin{enumerate}[label=(R\arabic*)]
\item For each $h'$ with $0\le h'\le r-2$, subtract from the row $(h',4)$ the row $(h',1)$ multiplied by $a(2-a)$, and from the row $(h',7)$ the row $(h',1)$ multiplied by $a\,\ell_3\,(1+t\mu)$.
\item Multiply by $W^{-1}$ the rows $(h',1)$ with $0\le h'\le r-2$, the rows $(r-1,1)$, $(r-1,4)$, $(r-1,7)$, and the fixed rows $4$, $10$, $13$.
If $p$ is odd, multiply by $W^{-1}$ in addition the rows $(r-1,10)$, $(r-1,13)$ and the fixed rows $1$, $7$.
\end{enumerate}
The rows multiplied in (R2) are called scaled.
The factors in (R1) are the quotients of the values of $\ell\langle x\rangle_\mu$ at $(ae_0,1)$ and at $(e_0+te_1,b)$ by its value $1/a$ at $(e_0,1)$, by \cref{tab:PE4:nodes}.
In odd characteristic the rows $(r-1,10)$ and $(r-1,13)$ and the fixed rows $1$ and $7$ are included in (R2) to have one rule for all second component rows.
This is harmless, and it is the convention under which the rank ceiling of \cref{sec:app:PE4:ceilings} and the certificates are stated.
Let $\widetilde Z$ be the resulting matrix.
Since (R1) and (R2) are invertible row operations over the field $k(W)$, $\widetilde Z$ and $Z$ have the same rank over $k(W)$.

\begin{proposition}\label{app:PE4:prop4}
Assume \eqref{eq:PE4:scalar} and \eqref{eq:PE4:cyclic}.
\begin{enumerate}[label=(\roman*)]
\item The entries of $\widetilde Z$ are polynomials of degree at most two in $W^{-1}$.
Write $\widetilde Z=Z^{(0)}+W^{-1}Z^{(1)}+W^{-2}Z^{(2)}$.
In an unscaled row, $Z^{(0)}$ and $Z^{(1)}$ are the coefficients of $W^0$ and $W^{-1}$ of the row after (R1); in a scaled row they are the coefficients of $W^1$ and of $W^0$.
\item For $1\le h\le r-2$ let $\mathcal R_h$ be the set of the $15$ rows $(h,k)$ with $k\ne1$ and $(h-1,1)$, and let $\mathcal C_h$ be the set of the $15$ columns of mode $h$.
Let $\mathcal R_{\mathrm{ex}}$ be the set of the remaining $45$ rows: $(0,k)$ with $k\ne1$, $(r-2,1)$, $(r-1,k)$ with $0\le k\le14$, and the $15$ fixed rows.
Let $\mathcal C_{\mathrm{ex}}$ be the set of the $48$ columns of the modes $0$ and $r-1$ and the fixed columns.
Then the entries of $Z^{(0)}$ vanish in $\mathcal R_h\times\mathcal C$ and in $\mathcal R\times\mathcal C_h$ for every set of columns $\mathcal C\ne\mathcal C_h$ and every set of rows $\mathcal R\ne\mathcal R_h$ of this list.
Equivalently, $Z^{(0)}$ is the direct sum of the square blocks on $\mathcal R_h\times\mathcal C_h$, $1\le h\le r-2$, and of the block on $\mathcal R_{\mathrm{ex}}\times\mathcal C_{\mathrm{ex}}$.
\end{enumerate}
\end{proposition}

\begin{proof}
We use \cref{app:PE4:prop3} throughout.
The terms with $W$ occur in the following places.
Firstly, a moving column of mode $h$ has terms with $W$ only in the rows of mode $h-1$, and only in the second component rows $1,4,7$, with the values $-\ell\langle x\rangle_{z^h}\hat\beta_h\zeta$ at the first three representatives; at $(e_0+e_\Delta,1)$ the factor $\ell$ vanishes.
Secondly, a fixed column has terms with $W$ on the moving nodes only in the rows $(r-1,1)$, $(r-1,4)$, $(r-1,7)$.
Thirdly, the terms with $W$ in the fixed rows lie in second component rows, at $(0,1)$ with the factor $2/a$, at $(\varepsilon,b)$, and at $(\xi e_\infty,y)$ with the factors $2/a$ and $J_\infty$.
In characteristic two $2/a=0$, and $J_\infty=0$ at $(e_\infty,1)$, so only the fixed rows $4$, $10$, $13$ have terms with $W$.

Let $0\le h'\le r-2$.
The terms with $W$ in the rows $(h',1)$, $(h',4)$, $(h',7)$ come only from the moving columns of mode $h'+1$, and their values are $-\frac1a\hat\beta_{h'+1}\zeta$, $-\ell\langle x\rangle_\mu\hat\beta_{h'+1}\zeta$ at $(ae_0,1)$ and at $(e_0+te_1,b)$, with $\mu=z^{h'+1}$.
So (R1) removes them from the rows $(h',4)$ and $(h',7)$.
After (R1) every row that still contains a term with $W$ is scaled in (R2).
Every term with $W^{-1}$ in a scaled row becomes a term with $W^{-2}$, and no term of higher order occurs.
This proves (i).

(ii) A row of $Z^{(0)}$ is the coefficient of $W^0$ of an unscaled row, or the coefficient of $W$ of a scaled row.
By \cref{app:PE4:prop3}(i) the terms without $W$ of a moving column of mode $h$ lie on the moving nodes in the rows of mode $h$, and at the fixed nodes they vanish unless $h\in\{0,r-1\}$: at $(0,1)$ and $(\varepsilon,b)$ the part $Z^{\mathrm{cyc}}\zeta$ vanishes outside $M_h$, and the other terms carry the factors $\Pi_h$, $\epsilon_h$ or $\epsilon_{h+1}$.
By \cref{app:PE4:prop3}(ii) the terms without $W$ of a fixed column lie on the moving nodes in the rows of the modes $0$ and $r-1$.
The operation (R1) adds to a row of mode $h'$ a multiple of a row of the same mode.
Now let $1\le h\le r-2$.
An unscaled row $(h,k)$ has, in $Z^{(0)}$, nonzero entries only in the columns of mode $h$, because $h\ne0,r-1$.
The scaled row $(h-1,1)$ has, in $Z^{(0)}$, entries only in the columns of mode $h$, because its terms with $W$ come from the moving columns of mode $h$ and $h-1\ne r-1$.
Conversely, the columns of mode $h$ have terms without $W$ only in the rows of mode $h$, and terms with $W$ only in the rows of mode $h-1$, and these are scaled only in the row $(h-1,1)$, since $h-1\le r-2$; at the fixed nodes they have no terms.
The scaled rows of mode $r-1$ have terms with $W$ only in the columns of mode $0$ and in the fixed columns.
The unscaled rows of the modes $0$ and $r-1$ have terms without $W$ only in the columns of their own mode and in the fixed columns, and the fixed rows have entries only in the columns of the modes $0$, $r-1$ and in the fixed columns.
The row $(r-2,1)$ has terms with $W$ only in the columns of mode $r-1$.
This proves (ii).
\end{proof}

\begin{definition}\label{app:PE4:def3}
For $1\le h\le r-2$ the interior block $M_h$ is the square matrix of size $15$ formed by the entries of $Z^{(0)}$ in the rows $(h,0),(h,2),(h,3),\dots,(h,14),(h-1,1)$, in this order, and in the columns of mode $h$, numbered $0$ to $14$ as in \cref{app:PE4:def2}.
The exceptional block consists of the two matrices $E_0$ and $E_1$ with $45$ rows and $48$ columns formed by the entries of $Z^{(0)}$ and of $Z^{(1)}$ in $\mathcal R_{\mathrm{ex}}\times\mathcal C_{\mathrm{ex}}$.
Their rows are numbered from $0$ to $44$: the rows $0,\dots,13$ are $(0,0),(0,2),(0,3),\dots,(0,14)$, the row $14$ is $(r-2,1)$, the rows $15,\dots,29$ are $(r-1,0),\dots,(r-1,14)$, and the rows $30,\dots,44$ are the fixed rows $0,\dots,14$.
Their columns are numbered from $0$ to $47$: the columns $0,\dots,14$ are those of mode $0$, the columns $15,\dots,29$ those of mode $r-1$, and the columns $30,\dots,47$ are the fixed columns $0,\dots,17$.
The first jet induced by $E_1$ is the map from the kernel of $E_0$ to the cokernel of $E_0$ that sends a vector $v$ to the class of $E_1v$.
\end{definition}

The interior block $M_h$ is the block $Z^{\mathrm{cyc}}_h$ of the cycle with three changes.
Its rows contain the terms without $W$ of \cref{app:PE4:prop3}(i), and the rows $4$ and $7$ are modified by (R1).
Its row $1$ is removed, because it is the term with $W$ of the mode $h+1$ and goes to the block $M_{h+1}$.
In its place it receives the row $(h-1,1)$, whose entries are the coefficients of $W$, that is, the second component $-\frac1a\hat\beta_h$ of the value at $(e_0,1)$.

\begin{proposition}\label{app:PE4:prop5}
Let $p$ be the characteristic of $k$.
\begin{enumerate}[label=(\roman*)]
\item There are a square matrix $M$ of size $15$ with entries in $\F_p(a,b,z,\lambda)$ and two matrices $E_0$, $E_1$ of size $45\times48$ with entries in $\F_p(a,b,z)$ with the following property.
For every $s$, $z$ as above, every $(a,b)\in k^2$ that satisfies \eqref{eq:PE4:scalar} and \eqref{eq:PE4:cyclic}, and every $1\le h\le r-2$, the interior block $M_h$ is the value of $M$ at $(a,b,z,z^h)$, and the exceptional block is the value of $E_0$, $E_1$ at $(a,b,z)$; these values are defined.
The matrix $M$ depends on $r$ and $h$ only through the state of the block: for odd $p$ the residue $H$ of $h$ modulo $p$, and for $p=2$ the residues of $r$ modulo $4$ and of $h$ modulo $2$.
The matrices $E_0$, $E_1$ do not depend on $r$ if $p$ is odd, and depend only on the residue of $r$ modulo $4$ if $p=2$.
\item After the substitution of values of $a$ and $b$ that satisfy \eqref{eq:PE4:scalar}, every entry of $M$ is a quotient of two polynomials in $z$ and $\lambda$ whose denominator is a product of powers of the masks $z$, $z-1$, $z+1$, $z^2+z+1$, $z^2+1$, $\lambda$, $\lambda-1$, $z\lambda-1$ and of $1+tz$.
The same holds for $E_0$ and $E_1$, with the masks in $z$ only.
\item If $p$ is odd, there are matrices with entries in $\Q(a,b,H,z,\lambda)$ and in $\Q(a,b,z)$ whose entries lie in the ring generated over $\Z[1/2]$ by $a$, $b$, $H$, $z$, $\lambda$ and by the inverses of $a$, $a-1$, $a-2$, $b$, $b-1$, $t$, $t-1$, $1+t$, $2+t$, $t+1-a$, of the masks and of $1+tz$, and from which $M$, $E_0$, $E_1$ are obtained by reduction modulo $p$ and the substitution of the residue of $h$ for $H$.
These matrices are the same for all odd $p$.
\end{enumerate}
\end{proposition}

\begin{proof}
The blocks are assembled from three kinds of entries, and we check the assertions for each.

Firstly, the blocks $Z^{\mathrm{cyc}}_h$ of the local construction for the cycle of length $r$, with $h$ in the modes that occur.
By \cref{sec:app:PE3} their entries are given by closed formulas in $a$, $b$, $z$, $\lambda$ and in the residues of $r$ and $h$; the only sums over the cycle that occur are evaluated as explicit integers, with the division by $2$ in $S_0=-(r-1)/2$ carried out in the integers when $p=2$.
In odd characteristic $r$ enters through its residue $N=-1$ and $h$ through $H$; in characteristic two through the residues of $r$ modulo $4$ and of $h$ modulo $2$.
The denominators are products of the scalar factors of \eqref{eq:PE4:scalar} with $1+t-r$ in place of $2+t$, of $a+1$, of the masks, of $1+tz$ and of $2$.
Since $1+t=b(1+a)$, the factor $a+1$ divides $1+t$, and in odd characteristic $1+t-r=2+t$.
The same formulas with $N=-1$ and with $H$ as a variable define the matrices over $\Q$ in (iii).

Secondly, the terms of \cref{app:PE4:prop3}, with the quantities of \cref{tab:PE4:nodes}, \eqref{eq:PE4:axis}, \eqref{eq:PE4:axisRT} and the forms of \cref{app:PE4:lem5}.
They are built by ring operations from $a$, $b$, $z$, $\lambda$, the coefficients $c$, $\beta$ of \eqref{eq:PE4:c}, the integer $r$ read in $k$, and divisions by $a$, $1-a$, $b$, $1-b$, $t$, $1-t$, $a(a-1)$, $K$, $q_\times$ and $1+t$.
The coefficients $c$ and $\beta$ have the denominators $b$, $b-1$, $1+t$, $1+t-r$ and $1+tz$.
The division by $K=(2-a)/(a(1-a))$ needs $a-2$, and $q_\times$ is $c_3(t+1-a)/((1+t)(1-b))$ with $c_3=-r(1+t)/(b(b-1)(1+t-r))$.
The mode enters only through $\lambda$, $\Pi_h$, $\epsilon_h$ and $\epsilon_{h+1}$, which are determined by the kind of the mode.
In odd characteristic $r=-1$ in $k$.
In characteristic two $r=1$ in $k$, since $r$ is odd, and the factors $2/a$ and $2r/a$ vanish.

Thirdly, the operations (R1) and (R2) and the selection of rows and columns.
The factors of (R1) are $a(2-a)$ and $a\ell_3(1+tz^{h'+1})$, and in the block $M_h$ the relevant one is $a\ell_3(1+t\lambda z)$.
In the exceptional block the modes $0$ and $r-1$ enter with $\lambda=1$ and $\lambda=z^{-1}$, which introduces powers of $z$ in the denominators, and the row $(r-2,1)$ enters through its terms with $W$, which are $-\frac1a\hat\beta_{r-1}$ and do not depend on $z^{r-2}$.

Together these give (i) and (ii), the denominators being the products listed.
For (iii) the same operations, performed over $\Z[1/2]$ with $N=-1$, give matrices with entries in the stated ring, and the entries in characteristic $p$ are obtained from them by reduction, because every operation commutes with reduction modulo $p$ when the denominators are units.
\end{proof}

\subsubsection{The lift of the first jet}\label{sec:app:PE4:lift}

The exceptional block does not have full rank: its rank is at most $43$ or $39$ by \cref{sec:app:PE4:ceilings}.
The missing rank has to come from the terms of first order in $W^{-1}$.
The next lemma is the algebraic statement that makes this work; it involves no limit.

\begin{lemma}\label{app:PE4:lem6}
Let $F$ be a field and $G=G_0+\eta G_1+\eta^2G_2+\cdots$ a matrix with $m$ rows and entries in the power series ring $F[[\eta]]$.
Suppose that after a permutation of rows and of columns $G_0$ is the direct sum of invertible square matrices $B_1,\dots,B_n$ and of a matrix $E_0$ with $m_0$ rows and $n_0\ge m_0$ columns.
Let $E_1$ be the block of $G_1$ in the rows and the columns of $E_0$.
Suppose that $E_0$ has rank $\rho$ and that the map $\ker E_0\to\coker E_0$, $v\mapsto[E_1v]$, has rank $m_0-\rho$.
Then $G$ has rank $m$ over the field of fractions of $F[[\eta]]$.
\end{lemma}

\begin{proof}
Write $G$ in block form, with the rows and columns of $B=\diag(B_1,\dots,B_n)$ first:
\[
G=\begin{pmatrix}B+\eta B'&\eta C\\ \eta D&E_0+\eta E_1+\eta^2E'\end{pmatrix},
\]
with $B'$, $C$, $D$, $E'$ over $F[[\eta]]$.
The off-diagonal blocks are divisible by $\eta$, because they vanish in $G_0$.
The determinant of $B+\eta B'$ is $\det B$ plus a multiple of $\eta$, a unit of $F[[\eta]]$, so $B+\eta B'$ is invertible over $F[[\eta]]$.
Elimination of these rows and columns leaves the Schur complement
\[
E=E_0+\eta E_1+\eta^2\bigl(E'-D(B+\eta B')^{-1}C\bigr)=E_0+\eta E_1+\eta^2E'',
\]
and $\rank G=\rank B+\rank E$.
Choose invertible matrices $P$, $Q$ over $F$ with $PE_0Q=\begin{pmatrix}I_\rho&0\\0&0\end{pmatrix}$.
The last $n_0-\rho$ columns of $Q$ form a basis of $\ker E_0$, and the last $m_0-\rho$ rows of $P$ give coordinates on $\coker E_0$.
In these bases the map $v\mapsto[E_1v]$ is the lower right block $J$ of $PE_1Q$, of size $(m_0-\rho)\times(n_0-\rho)$.
So
\[
PEQ=\begin{pmatrix}I_\rho+\eta X&\eta X'\\ \eta X''&\eta J+\eta^2X'''\end{pmatrix}
\]
with matrices $X,\dots,X'''$ over $F[[\eta]]$.
The upper left block is invertible over $F[[\eta]]$, and its Schur complement is $\eta J+\eta^2X''''$ with $X''''=X'''-X''(I_\rho+\eta X)^{-1}X'$.
By hypothesis $J$ has a nonzero minor of size $m_0-\rho$.
The same minor of $\eta J+\eta^2X''''$ is $\eta^{m_0-\rho}$ times that minor plus a multiple of $\eta^{m_0-\rho+1}$, so it is nonzero.
Hence $\rank E=\rho+(m_0-\rho)=m_0$, and $\rank G=\rank B+m_0=m$.
\end{proof}

\begin{proposition}\label{app:PE4:prop6}
Let $\rho=43$ if $p=2$ and $\rho=39$ if $p$ is odd.
Let $(a,b)\in k^2$ satisfy \eqref{eq:PE4:scalar} and \eqref{eq:PE4:cyclic}.
Suppose that every interior block $M_h$, $1\le h\le r-2$, is invertible at $(a,b)$, that $E_0$ has rank $\rho$ at $(a,b,z)$, and that the first jet induced by $E_1$ has rank $45-\rho$ there.
Then $Z$ is onto for all but finitely many $W\in k$, the transported differential of the layer with an appended coordinate is onto for these $W$, and $\mathcal P_{s,3}$ implies $\mathcal P_{s+1,3}$ over $k$.
\end{proposition}

\begin{proof}
Put $\eta=W^{-1}$.
By \cref{app:PE4:prop4} the matrix $\widetilde Z$ is a polynomial in $\eta$, and $Z^{(0)}$ is the direct sum of the blocks $M_h$ and of $E_0$, which has $45$ rows and $48$ columns.
The block of $Z^{(1)}$ in the rows and columns of $E_0$ is $E_1$.
By \cref{app:PE4:lem6}, applied over $F=k$, the matrix $\widetilde Z$ has full row rank over the field of fractions of $k[[\eta]]$.
So some minor of $\widetilde Z$ of full size is a nonzero polynomial in $\eta$.
The corresponding minor of $Z$ is this polynomial times a power of $W$, because (R1) does not change minors of full size and (R2) multiplies rows by $\eta$, and the change to mode coordinates multiplies it by a nonzero constant.
It is a nonzero Laurent polynomial in $W$, with finitely many zeros.
For every other $W\ne0$ the matrix $Z$ is onto.
By \cref{app:PE4:prop1}(iv) the residual matrix is onto, by \cref{app:PE4:lem2} the transported differential is onto, and the induction step of \cref{sec:app:PE1} gives the implication.
The field $k$ is infinite, so such a $W$ exists.
\end{proof}

No analytic limit is used in this argument.
The parameter $W$ is an element of $k$, and the statement is that a certain nonzero Laurent polynomial in $W$ does not vanish.

\subsubsection{The rank ceilings}\label{sec:app:PE4:ceilings}

\Cref{app:PE4:prop6} asks for the rank $\rho$ of $E_0$ at one pair of parameters that serves all blocks at once.
The interior blocks are square, and each of them is invertible on an open set of parameters, if on any.
A rank equal to $\rho<45$ is different: the set of parameters at which $E_0$ has rank at least $\rho$ is open, but the set at which it has rank exactly $\rho$ need not be.
If the rank of $E_0$ could exceed $\rho$ at most parameters, then a certificate of rank $\rho$ at a sample would not give an open set, and the first jet would not be defined on one.
The ceilings below exclude this.
They say that the rank of $E_0$ never exceeds $\rho$, and they are proved by exhibiting $48-\rho$ independent vectors in the kernel of $E_0$ over a field of rational functions, so that they hold identically and not only at samples.

In characteristic two the ceiling is proved on the curve $b=a^2+a+1$.
On this curve
\[
t=b(a+1)-1=(a^2+a+1)(a+1)-1=a^3+2a^2+2a=a^3 .
\]

\begin{proposition}\label{app:PE4:prop7}
Let $p=2$, fix the residue $3$ or $1$ of $r$ modulo $4$, and regard $E_0$ as a matrix over $\F_2(z,a)$ by the substitution $b=a^2+a+1$.
\begin{enumerate}[label=(\roman*)]
\item The five vectors $v^{(1)},\dots,v^{(5)}$ described in \cref{tab:PE4:kernel2} lie in the kernel of $E_0$.
They are the same for both residues of $r$.
\item They are linearly independent over $\F_2(z,a)$, so $\rank E_0\le43$ over $\F_2(z,a)$.
\item At every point $(a,a^2+a+1,z)$ of $k^3$ at which the entries of $E_0$ are defined, $E_0$ has rank at most $43$.
\end{enumerate}
\end{proposition}

\begin{table}[ht]
\centering
\small
\begin{tabular}{@{}cll@{}}
\toprule
vector & columns of the support & entries\\
\midrule
$v^{(1)}$ & $20$ & $1$\\
$v^{(2)}$ & $39$, $41$ & $1$, $1$\\
$v^{(3)}$ & $35$, $45$ & $1$, $1+a+a^2$\\
$v^{(4)}$ & $15,16,17,18,19,22,24,25,26,27,28,29,40$ & polynomials with $2442$ monomials in all\\
$v^{(5)}$ & $1,4,5,6,31,35,37,38,43,44$ & see \eqref{eq:PE4:v5}\\
\bottomrule
\end{tabular}
\caption{Kernel vectors of $E_0$ in characteristic two on the curve $b=a^2+a+1$. The distinguished column of each vector is the last column of its support.}\label{tab:PE4:kernel2}
\end{table}

The entries of $v^{(5)}$, in the order of its support, are
\begin{equation}\label{eq:PE4:v5}
\begin{gathered}
a^4+a^8+za^7+za^{11},\quad a^3+a^6+za^6+za^9,\quad a^7+a^8+za^6+za^7+za^8+za^9,\quad 1+za^3,\\
a^4+a^8+za^7+za^{11},\quad a^5+a^6+a^8+a^9+za^8+za^9+za^{11}+za^{12},\\
a^3+a^6+za^6+za^9,\quad a^3+a^6+za^6+za^9,\quad 1+a^3+za^3+za^6,\quad 1+a^3+za^3+za^6 .
\end{gathered}
\end{equation}
The vector $v^{(1)}$ says that the column $20$ of $E_0$, the coordinate $\chi_2$ of the mode $r-1$, vanishes; $v^{(2)}$ says that the columns $39$ and $41$, the fixed columns $(\mathbf Q_2,1)$ and $(\mathbf Q_2,y)$, are equal; and $v^{(3)}$ says that the column $35$, the fixed column $(Q_y,y)$, is $b=1+a+a^2$ times the column $45$, the transported column of $1$, in characteristic two.
The entries of $v^{(4)}$ are polynomials in $z$ and $a$ of degree at most $16$ in $z$ and at most $36$ in $a$, all of whose coefficients are $1$.

\begin{proof}
(i) This is an identity between rational functions in $z$ and $a$ over $\F_2$.
For each vector and each row of $E_0$ one multiplies the row by the least common multiple of the denominators of its entries in the support, which gives polynomials, and one checks that the sum of the products with the entries of the vector is the zero polynomial.
This is a finite exact computation with polynomials over $\F_2$, which has been carried out for all $45$ rows, all five vectors and both residues of $r$; see \cref{app:PE4:rem1}.
Independently of the stored vectors, the existence of each of them was verified by an exact elimination without fractions: on the columns of the support other than the distinguished one the matrix has rank one less than the size of the support, and the distinguished column lies in their span.

(ii) The distinguished columns $20$, $41$, $45$, $40$, $44$ are the last columns of the five supports.
Each of them belongs to the support of exactly one of the vectors, and the entry of that vector in it is nonzero: it is $1$ for $v^{(1)}$ and $v^{(2)}$, $1+a+a^2$ for $v^{(3)}$, a polynomial with $184$ monomials for $v^{(4)}$, and $1+a^3+za^3+za^6$ for $v^{(5)}$.
A linear relation among the five vectors would therefore have all coefficients zero.
So the kernel of $E_0$ over $\F_2(z,a)$ has dimension at least $5$, and $\rank E_0\le48-5=43$.

(iii) By (ii) every minor of $E_0$ of size $44$ is the zero rational function.
At a point at which all entries of $E_0$ are defined, such a minor is a polynomial in the values of the entries, and this value is the value of the zero rational function.
So all minors of size $44$ vanish there.
This holds also when some of the vectors $v^{(j)}$ vanish at the point, since the argument does not use their values.
\end{proof}

In odd characteristic the ceiling holds without a restriction on $(a,b)$, and it is proved in characteristic zero.

\begin{proposition}\label{app:PE4:prop8}
Let $E_0^{\Q}$ be the matrix over $\Q(a,b,z)$ of \cref{app:PE4:prop5}(iii) that reduces to $E_0$ in every odd characteristic.
\begin{enumerate}[label=(\roman*)]
\item The $18$ columns with the numbers $15,16,\dots,29$ and $39,40,41$ of $E_0^{\Q}$ vanish outside the $11$ rows
\[
14,\ 15,\ 17,\ 18,\ 20,\ 21,\ 23,\ 24,\ 26,\ 27,\ 29 .
\]
\item On the columns of the set $S_{44}=\{1,4,5,6,31,33,35,36,37,38,42,43,44\}$ other than $44$ the matrix $E_0^{\Q}$ has rank $12$, and on all of $S_{44}$ it has rank $12$.
On the columns of $S_{45}=\{1,4,5,6,31,33,35,36,37,42,43,45\}$ other than $45$ it has rank $11$, and on all of $S_{45}$ it has rank $11$.
\item The rank of $E_0^{\Q}$ over $\Q(a,b,z)$ is at most $39$.
\item Let $p$ be odd.
At every point $(a,b,z)\in k^3$ at which the entries of $E_0$ are defined, $E_0$ has rank at most $39$.
\end{enumerate}
\end{proposition}

\begin{proof}
(i) and (ii) are exact computations over $\Q(a,b,z)$, with $a$ and $b$ independent.
For (i) every entry of the $18$ columns outside the $11$ rows is computed and found to be zero.
For (ii) each row of the submatrix on the support is multiplied by the least common multiple of the denominators of its entries and divided by the greatest common divisor of the resulting polynomials.
Then an elimination without fractions is performed with exchanges of rows and of the columns other than the distinguished one.
At each stage every entry $A_{ij}$ of the remaining matrix is replaced by $(A_{ij}A_{kk}-A_{ik}A_{kj})/p_{k-1}$, where $A_{kk}$ is the current pivot and $p_{k-1}$ the preceding one, with $p_0=1$, and all these divisions are exact divisions of polynomials in $\Z[a,b,z]$.
The elimination finds $12$, respectively $11$, nonzero pivots in the columns other than the distinguished one, and after it the remaining entries of the distinguished column are the zero polynomial in every row.
See \cref{app:PE4:rem2}.

(iii) By (i) the $18$ columns of (i) span a space of dimension at most $11$, so there are at least $7$ independent vectors in the kernel of $E_0^{\Q}$ supported on these columns.
By (ii) the columns of $S_{44}$ other than $44$ are independent and the column $44$ is a combination of them; so there is a vector in the kernel supported on $S_{44}$ whose entry in the column $44$ is $1$.
In the same way there is a vector in the kernel supported on $S_{45}$ whose entry in the column $45$ is $1$.
The column $44$ does not belong to $S_{45}$ or to the $18$ columns of (i), and the column $45$ does not belong to $S_{44}$ or to them.
So in a linear relation among the nine vectors the coefficients of the last two vanish, and then the others vanish.
Hence the kernel has dimension at least $9$ and $\rank E_0^{\Q}\le48-9=39$.

(iv) By (iii) every minor of size $40$ of $E_0^{\Q}$ is zero in $\Q(a,b,z)$.
By \cref{app:PE4:prop5}(iii) the entries of $E_0^{\Q}$ lie in the ring $\mathcal R$ generated over $\Z[1/2]$ by $a$, $b$, $z$ and by the inverses of finitely many polynomials with integer coefficients, each of which has a coefficient $\pm1$ and is therefore nonzero modulo $p$.
So $\mathcal R$ is a localization of $\Z[1/2][a,b,z]$, reduction modulo $p$ is a ring homomorphism from $\mathcal R$ to $\F_p(a,b,z)$, and it maps $E_0^{\Q}$ to $E_0$.
The minors of size $40$ are zero in $\mathcal R$, so their images, which are the minors of size $40$ of $E_0$, are zero in $\F_p(a,b,z)$.
As in the proof of \cref{app:PE4:prop7}(iii), they vanish at every point at which the entries of $E_0$ are defined.
\end{proof}

The kernel vectors in (ii) are not needed in explicit form, and the argument in (iv) does not require that the pivots of the elimination remain nonzero modulo $p$.
Only the vanishing of the minors of size $40$, which is a consequence of (iii), is reduced.

\begin{remark}\label{app:PE4:rem1}
The ceiling in characteristic two rests on the following files of the directory \texttt{30\_round75\_sources} of the source package, which are repeated in the later archives.
\begin{itemize}
\item \texttt{continuation\_round75\_kernel\_polynomials\_1.json},\newline \texttt{continuation\_round75\_kernel\_polynomials\_3.json}.\newline
For the residues $1$ and $3$ of $r$ modulo $4$ they contain the five supports, the distinguished columns and the five vectors, as lists of monomials in $z$ and $a$ with the coefficient $1$; the vectors in the two files are the same.
The identities $E_0v^{(j)}=0$ are verified from these files by direct multiplication of polynomials over $\F_2$, without any elimination.
\item \texttt{continuation\_round75\_rankcap\_rankonly\_1.json},\newline \texttt{continuation\_round75\_rankcap\_rankonly\_3.json}.\newline
They contain the outcome of the independent elimination without fractions: the ranks $0,1,1,12,9$ of the matrix on the supports without the distinguished columns, equal to the ranks on the full supports.
\end{itemize}
The matrix $E_0$ in these computations is built from the closed formulas of \cref{app:PE4:prop3,app:PE4:prop4} and of \cref{sec:app:PE3}.
Their implementation was compared, entry by entry, with a direct construction of $Z$ by differentiation, elimination of all pairs, change to mode coordinates and extraction of the three coefficients of the Laurent polynomial in $W$ from three values of $W$, with a check at a fourth value.
This comparison was made for the cycle lengths $5$, $7$, $9$ in characteristic two over finite fields.
\end{remark}

\begin{remark}\label{app:PE4:rem2}
The ceiling in odd characteristic is stored in the file
\begin{itemize}
\item \texttt{continuation\_round76\_odd\_rankcap\_0\_free.json}
\end{itemize}
of the directory \texttt{30\_round76\_sources}.
It lists the $11$ rows and the $18$ columns of \cref{app:PE4:prop8}(i), the two supports with their distinguished columns, and the outcome of the computation over $\Q[a,b,z]$.
The kernel vectors themselves are not stored.
The same computation was repeated over $\F_5(z,a)$ and $\F_7(z,a)$ on the curve $b=a^2+1$, with the same outcome, in the files
\begin{itemize}
\item \texttt{continuation\_round76\_odd\_rankcap\_5\_1.json},\newline \texttt{continuation\_round76\_odd\_rankcap\_7\_1.json};
\end{itemize}
these two computations are checks and are not used in the proof.
The implementation of $E_0$ in odd characteristic was compared entry by entry with the direct construction described in \cref{app:PE4:rem1}, including both matrices $E_0$ and $E_1$, for the pairs $(p,r)=(3,5),(3,8),(3,11),(5,9),(7,6),(11,10),(13,12)$.
At the samples used there $E_0$ had rank $39$ and the first jet rank $6$, except for one sample with $(p,r)=(3,11)$, where the ranks were $38$ and $7$.
Such comparisons at finitely many points are checks of the implementation and do not enter the proof.
\end{remark}

\subsubsection{One choice of parameters for all blocks}\label{sec:app:PE4:common}

The hypothesis of \cref{app:PE4:prop6} concerns one pair $(a,b)$.
Certificates, however, show that each block separately has the required property at some point, and the points may differ from block to block.
The next proposition passes from the separate statements to one pair of parameters.
For the interior blocks this is the usual argument: a nonzero rational function on an irreducible variety does not vanish on a nonempty open set, and finitely many nonempty open sets meet.
For the exceptional block the ceiling is needed.

\begin{proposition}\label{app:PE4:prop9}
Let $\rho=43$ if $p=2$ and $\rho=39$ if $p$ is odd.
Let $Y\subseteq k^2$ be the plane, or an irreducible curve in the plane of the parameters $(a,b)$, such that the polynomial $1-(-t)^r$ does not vanish identically on $Y$.
If $p=2$, let $Y$ be contained in the curve $b=a^2+a+1$.
Suppose the following.
\begin{enumerate}[label=(\alph*)]
\item For every $h$ with $1\le h\le r-2$ there is a point of $Y$ that satisfies \eqref{eq:PE4:scalar} and at which $M_h$ is defined and invertible.
\item There is a point $y_0\in Y$ that satisfies \eqref{eq:PE4:scalar} and at which $E_0$ and $E_1$ are defined, $E_0$ has rank $\rho$ and the first jet induced by $E_1$ has rank $45-\rho$.
\end{enumerate}
Then there is a point of $Y$ at which \eqref{eq:PE4:scalar} and \eqref{eq:PE4:cyclic} hold, all $M_h$ are invertible, $E_0$ has rank $\rho$ and the first jet has rank $45-\rho$.
Consequently $\mathcal P_{s,3}$ implies $\mathcal P_{s+1,3}$ over $k$.
\end{proposition}

\begin{proof}
Here $M_h$, $E_0$, $E_1$ are the matrices of \cref{app:PE4:prop5}(i) with $z$ fixed and $\lambda=z^h$, so their entries are rational functions on $Y$.
The points of $Y$ at which \eqref{eq:PE4:scalar} holds form an open set $U_0$, which is nonempty by (b).
For each $h$ the points of $U_0$ at which $M_h$ is defined and $\det M_h\ne0$ form an open set $U_h$, which is nonempty by (a).
The points at which \eqref{eq:PE4:cyclic} holds form an open set $U_c$, nonempty by hypothesis.

We show that the conditions on the exceptional block hold on a nonempty open subset of $Y$.
Since $E_0(y_0)$ has rank $\rho$, some square submatrix $A$ of $E_0$ of size $\rho$ has a nonzero determinant at $y_0$.
Let $V$ be the set of the points of $U_0$ at which all entries of $E_0$ and $E_1$ are defined and $\det A\ne0$; it is open and contains $y_0$.
After a permutation of the rows and of the columns write
\[
E_0=\begin{pmatrix}A&B\\ C&D\end{pmatrix},\qquad
P=\begin{pmatrix}A^{-1}&0\\ -CA^{-1}&I\end{pmatrix},\qquad
Q=\begin{pmatrix}I&-A^{-1}B\\ 0&I\end{pmatrix},\qquad
PE_0Q=\begin{pmatrix}I&0\\ 0&S\end{pmatrix},
\]
with $S=D-CA^{-1}B$.
The entries of $P$, $Q$, $S$ are rational functions on $Y$ defined on $V$, and $P$, $Q$ are invertible at every point of $V$.
By \cref{app:PE4:prop7}(iii) if $p=2$, and by \cref{app:PE4:prop8}(iv) if $p$ is odd, the rank of $E_0$ is at most $\rho$ at every point of $V$.
Hence $S$ vanishes at every point of $V$, and since $Y$ is irreducible, $S$ is the zero rational function.
So at every point of $V$ the matrix $E_0$ has rank $\rho$, its kernel is spanned by the last $48-\rho$ columns of $Q$, and the last $45-\rho$ rows of $P$ give coordinates on its cokernel.
In these bases the first jet is the lower right block $J$ of $PE_1Q$, a matrix of rational functions defined on $V$.
At $y_0$ it has rank $45-\rho$, so some minor of $J$ of size $45-\rho$ does not vanish at $y_0$.
The points of $V$ at which this minor does not vanish form a nonempty open set $U_{\mathrm{ex}}$, on which $E_0$ has rank $\rho$ and the first jet has rank $45-\rho$.

The variety $Y$ is irreducible, so the finitely many nonempty open sets $U_1,\dots,U_{r-2}$, $U_{\mathrm{ex}}$ and $U_c$ have a common point.
At this point \cref{app:PE4:prop6} applies.
\end{proof}

On the plane the polynomial $1-(-t)^r$ is $1$ at $(a,b)=(0,1)$, where $t=0$.
On the curve $b=a^2+a+1$ in characteristic two it is $1+a^{3r}$, and on the curve $b=a^2+1$ in odd characteristic it is $1-(-t)^r$ with $t=a^3+a^2+a$; neither vanishes identically.
The ceilings are what makes the rank condition open.
Without them the argument would stop at the set $V$, on which the rank of $E_0$ is only known to be at least $\rho$.

\subsubsection{Integer detectors at the inseparable residue}\label{sec:app:PE4:integer}

In odd characteristic every inseparable step has the same state for its exceptional block, and its interior blocks differ only by the mode residue $H$.
Moreover the matrices come from characteristic zero by \cref{app:PE4:prop5}(iii).
So one computation over $\Q$ can serve all odd primes at once, apart from those that divide the integers that occur in it.
This subsection carries out this computation.
The interior blocks are treated for all mode residues together, by computing their determinants with $H$ as a variable.
The exceptional block is treated by an elimination over $\Q(z)$ whose pivots are all kept track of.

The proof uses polynomials in $z$ and $\lambda$ whose zeros must be avoided.
We call
\[
z,\quad z-1,\quad z+1,\quad z^2+z+1,\quad z^2+1,\quad \lambda,\quad \lambda-1,\quad z\lambda-1
\]
the masks of the interior blocks, and the first five of them the masks of the exceptional block.
A point $(z_0,\lambda_0)\in k^2$, or $z_0\in k$, is permitted if no mask vanishes at it.

\begin{lemma}\label{app:PE4:lem7}
Let $z$ be a primitive $r$th root of unity in $k$ with $r\ge5$, and let $1\le h\le r-2$.
Then $(z,z^h)$ is permitted for the interior blocks and $z$ is permitted for the exceptional block.
\end{lemma}

\begin{proof}
A zero of $z-1$, $z+1$, $z^2+z+1$ or $z^2+1$ satisfies $z^2=1$, $z^3=1$ or $z^4=1$, so its multiplicative order is at most $4$, and $z\ne0$.
For $\lambda=z^h$ we have $\lambda\ne0$, $\lambda=1$ only if $r$ divides $h$, and $z\lambda=1$ only if $r$ divides $h+1$; both are excluded by $1\le h\le r-2$.
\end{proof}

For integers $a$, $b$, with $t=b(a+1)-1$, put
\[
v_\times(a,b)=2\,a(a-1)(a-2)\,b(b-1)\,t(t-1)(1+t)(2+t)(t+1-a).
\]
For an odd prime $p$ that does not divide $v_\times(a,b)$, the residues of $a$ and $b$ satisfy \eqref{eq:PE4:scalar}, since $r=-1$ in characteristic $p$.

\begin{lemma}\label{app:PE4:lem8}
Let $(a,b)$ be a pair of integers with $v_\times(a,b)\ne0$, and let $\mathcal R_{a,b}$ be the ring generated over $\Z[1/v_\times(a,b)]$ by $H$, $z$, $\lambda$ and the inverses of the masks and of $1+tz$.
\begin{enumerate}[label=(\roman*)]
\item The entries of the matrix of \cref{app:PE4:prop5}(iii) of the interior blocks, at the sample $(a,b)$, lie in $\mathcal R_{a,b}$, and so do those of $E_0^{\Q}$, $E_1^{\Q}$ at $(a,b)$, which do not contain $H$ and $\lambda$.
\item Suppose that the determinant of the interior matrix at $(a,b)$ does not contain $H$.
Write it as a reduced quotient $N_*/D_*$ of polynomials in $z$, $\lambda$ with rational coefficients.
Let $P$ be the polynomial with coprime integer coefficients obtained from $N_*D_*(1+tz)$ by division by the masks, each as often as possible, and by a rational number, and let $c$ be the product of $v_\times(a,b)$ with the numerators and the denominators of the rational numbers by which $N_*$ and $D_*$ differ from polynomials with coprime integer coefficients.
Let $p$ be an odd prime that does not divide $c$, and let $(z_0,\lambda_0)\in k^2$ be permitted with $P(z_0,\lambda_0)\ne0$ in $k$.
Then for every $H\in k$ the interior matrix in characteristic $p$ at the residues of $(a,b)$ is defined at $(z_0,\lambda_0)$ and invertible there.
\item Perform the elimination of $E_0^{\Q}$ at $(a,b)$ over $\Q(z)$ described in the proof of \cref{app:PE4:lem6}, with exchanges of rows and of columns, and the elimination of the matrix $J$ of the first jet.
Suppose that it ends with $39$ pivots for $E_0^{\Q}$ and $6$ pivots for $J$.
Let $Q$ be the polynomial with coprime integer coefficients obtained as follows: take the least common multiple of the polynomials with coprime integer coefficients associated with the denominators of all entries of $E_0^{\Q}$ and $E_1^{\Q}$, with the numerators and denominators of the $45$ pivots, with the numerator and denominator of $q_\times$, and with $1+tz$; then divide by the masks as often as possible.
Let $c$ be the least common multiple of $v_\times(a,b)$ and of the numerators and denominators of the rational numbers by which these polynomials differ from their associated polynomials with coprime integer coefficients.
Let $p$ be an odd prime that does not divide $c$, and let $z_0\in k$ be permitted with $Q(z_0)\ne0$ in $k$.
Then in characteristic $p$, at the residues of $(a,b)$, the matrices $E_0$ and $E_1$ are defined at $z_0$, $E_0$ has rank $39$ there, and the first jet has rank $6$.
\end{enumerate}
\end{lemma}

\begin{proof}
(i) By \cref{app:PE4:prop5}(iii) the entries lie in the ring generated over $\Z[1/2]$ by $a$, $b$, $H$, $z$, $\lambda$ and the inverses of the ten scalar factors, of the masks and of $1+tz$.
At an integer pair $(a,b)$ the ten scalar factors become integers whose product with $2$ is $v_\times(a,b)$.

(ii) Let $\Delta$ be the determinant.
By (i), $\Delta=A/(m\mu)$ with $A\in\Z[H,z,\lambda]$, an integer $m$ whose prime factors divide $v_\times(a,b)$, and a product $\mu$ of powers of the masks and of $1+tz$.
Since $\Delta$ does not contain $H$, neither does $A$.
Write $N_*=n\tilde N$ and $D_*=d\tilde D$ with rational $n$, $d$ and polynomials $\tilde N$, $\tilde D$ with coprime integer coefficients.
From $A\,d\tilde D=n\tilde N\,m\mu$ and the coprimality of $\tilde N$ and $\tilde D$ it follows that $\tilde D$ divides $\mu$, so $\tilde D$ is, up to sign, a product of masks and of powers of $1+tz$, these being polynomials with coprime integer coefficients.
Hence $P=\pm\tilde N'(1+tz)^e$ with $e\ge1$, where $\tilde N'$ is $\tilde N$ divided by its mask factors.
Now reduce modulo $p$.
Since $p\nmid c$, the numbers $n$, $d$, $m$ are units modulo $p$, and the identity $A\,d\tilde D=n\tilde Nm\mu$ reduces to an identity of polynomials over $\F_p$.
At $(z_0,\lambda_0)$ the masks do not vanish, and $P(z_0,\lambda_0)\ne0$ gives $1+tz_0\ne0$ and $\tilde N'(z_0,\lambda_0)\ne0$.
So $\tilde N$, $\tilde D$ and $\mu$ do not vanish at the point, hence neither does the reduction of $A$.
The reductions of the entries of the matrix are defined at the point, because their denominators divide powers of $m\mu$, and the reduction of $\Delta$, which is their determinant, is $\bar A/(\bar m\bar\mu)\ne0$ there.
By \cref{app:PE4:prop5}(iii) the reduced matrix, with the residue of $h$ substituted for $H$, is the interior matrix in characteristic $p$; the argument holds for every value of $H$.

(iii) Every quantity that occurs in the elimination is obtained from the entries by additions, multiplications and divisions by pivots.
Each pivot and each entry denominator is a rational function of $z$ whose numerator and denominator are, up to rational factors whose numerators and denominators divide $c$, products of masks and of factors of $Q$, by the theorem of Gauss on contents.
At $z_0$ the masks and $Q$ do not vanish modulo $p$, so all entries and pivots lie in the local ring of $\Z_{(p)}[z]$ at the point $z_0$ modulo $p$, and the pivots are units there.
So the elimination specializes to an elimination of $E_0$ at $z_0$ in characteristic $p$ with $39$ nonzero pivots, after which the remaining rows are zero, since they are zero as rational functions.
Hence $E_0$ has rank $39$ at $z_0$, the specialized back substitution gives a basis of its kernel, and the specialized matrix $J$ represents the first jet.
Its $6$ pivots are units, so the first jet has rank $6$.
The entries are defined at $z_0$ because their denominators are among the polynomials of the definition of $Q$.
\end{proof}

\begin{proposition}\label{app:PE4:prop10}
Consider the interior matrix over $\Q(a,b,H,z,\lambda)$ of \cref{app:PE4:prop5}(iii) at the four samples $(a,b)=(3,b)$, $b=2,3,4,5$.
\begin{enumerate}[label=(\roman*)]
\item For each of them the determinant is a reduced quotient $N_b/D_b$ of polynomials in $z$ and $\lambda$ with rational coefficients that do not contain $H$.
The numerator has degree $7$ in $z$ and $11$ in $\lambda$, and the denominator is a rational constant times $\lambda^4(1+tz)^3$, with $t=4b-1$.
Let $P_b$ and $c_b$ be the polynomial and the integer of \cref{app:PE4:lem8}(ii).
Each $P_b$ has degree $11$ in $z$ and $11$ in $\lambda$, and
\[
c_2=76796880814080,\quad c_3=13752437246653248000,\quad c_4=22422837445229193619046400,
\]
\[
c_5=27263537996121907200000000 .
\]
\item Let $R_1$ and $R_2$ be the polynomials with coprime integer coefficients obtained from the resultants $\operatorname{Res}_\lambda(P_2,P_3)$ and $\operatorname{Res}_\lambda(P_4,P_5)$ by division by the masks $z$, $z-1$, $z+1$, $z^2+z+1$, $z^2+1$, each as often as possible, and by integers $c'$ and $c''$.
Both have degree $224$, and their reductions modulo $103$ have degree $224$ and are coprime.
Hence $\operatorname{Res}_z(R_1,R_2)$ is a nonzero integer.
\item Let $C_{\mathrm{int}}$ be the least common multiple of $c_2,c_3,c_4,c_5,c',c''$; it is
\[
C_{\mathrm{int}}=15972248685807416559111898143286886400000000=2^{34}\,3^{16}\,5^{8}\,7^{4}\,11^{2}\,13^{5}\,17^{5}\,19^{2}.
\]
Put $B_{\mathrm{int}}=C_{\mathrm{int}}\,\lvert\operatorname{Res}_z(R_1,R_2)\rvert$.
For every odd prime $p\nmid B_{\mathrm{int}}$, every $s$ divisible by $p$ with $s\ge6$, every primitive $r$th root of unity $z\in k$ and every $1\le h\le r-2$ there is $b\in\{2,3,4,5\}$ such that the residues of $(3,b)$ satisfy \eqref{eq:PE4:scalar} and the interior block $M_h$ is defined and invertible at them.
\end{enumerate}
\end{proposition}

\begin{proof}
(i) and (ii) are exact computations over $\Q$.
The determinants in (i) are computed by an elimination without fractions in the ring of polynomials in $H$, $z$, $\lambda$, after the rows have been multiplied by the least common multiples of their denominators; $H$ is a variable throughout, and the results do not contain it.
In (ii) the resultants with respect to $\lambda$ are computed exactly, and the resultant of $R_1$ and $R_2$ is not expanded.
It is nonzero because its residue modulo $103$ is the resultant of the two reductions, which keep the degree $224$ and are coprime.

(iii) Let $p$, $s$, $z$, $h$ be as stated and put $\lambda_0=z^h$.
By \cref{app:PE4:lem7} the point $(z,\lambda_0)$ is permitted.
Suppose that $P_2,\dots,P_5$ all vanish at $(z,\lambda_0)$ in characteristic $p$.
The resultant $\operatorname{Res}_\lambda(P_2,P_3)$ is a combination $UP_2+VP_3$ with $U,V\in\Z[z,\lambda]$, so it vanishes at $z$.
It equals $c'$ times a product of masks times $R_1$, and $c'$ divides $C_{\mathrm{int}}$, which is prime to $p$.
So $R_1(z)=0$, and in the same way $R_2(z)=0$.
The resultant $\operatorname{Res}_z(R_1,R_2)$ is a combination of $R_1$ and $R_2$ with integer polynomial coefficients, so it is divisible by $p$, against $p\nmid B_{\mathrm{int}}$.
Hence some $P_b$ does not vanish at $(z,\lambda_0)$.
Since $p\nmid c_b$, \cref{app:PE4:lem8}(ii) shows that the interior matrix at the residues of $(3,b)$, with the residue of $h$ for $H$, is defined and invertible at $(z,\lambda_0)$.
By \cref{app:PE4:prop5}(i) this is $M_h$.
The scalar conditions hold because $v_\times(3,b)$ divides $c_b$.
\end{proof}

\begin{proposition}\label{app:PE4:prop11}
Consider the matrices $E_0^{\Q}$, $E_1^{\Q}$ of \cref{app:PE4:prop5}(iii) at the nine samples $(3,b)$ with $2\le b\le9$ and $(4,2)$, numbered from $0$ to $8$ in this order.
\begin{enumerate}[label=(\roman*)]
\item For each sample the elimination of \cref{app:PE4:lem8}(iii) ends with $39$ pivots for $E_0^{\Q}$ and $6$ pivots for $J$.
Let $Q_i$ and $c_i$ be the polynomial and the integer of \cref{app:PE4:lem8}(iii) for the sample $i$.
The polynomial $Q_i$ has degree $47$ for eight samples and degree $35$ for the sample $(3,5)$.
\item For the ten index pairs $(i,j)=(0,1),(0,2),\dots,(0,8),(1,2),(1,3)$ the polynomials $Q_i$ and $Q_j$ are coprime.
Put $K_{ij}=\lcm(c_i,c_j)\,\lvert\operatorname{Res}_z(Q_i,Q_j)\rvert$, and let $B_{\mathrm{exc}}$ be the greatest common divisor of these ten nonzero integers.
It is a positive integer with $2273$ binary digits.
\item For every odd prime $p\nmid B_{\mathrm{exc}}$, every $s$ divisible by $p$ with $s\ge6$ and every primitive $r$th root of unity $z\in k$ there is a sample $i$ whose residues satisfy \eqref{eq:PE4:scalar} and at which $E_0$ and $E_1$ are defined at $z$, $E_0$ has rank $39$ and the first jet has rank $6$.
\end{enumerate}
\end{proposition}

\begin{proof}
(i) and (ii) are exact computations over $\Q(z)$ and over $\Z$.
In (i) the elimination is Gaussian elimination over $\Q(z)$ with exchanges of rows and of columns; the remaining six rows of the transformed $E_0^{\Q}$ are zero as rational functions, and $J$, with $6$ rows and $9$ columns, is formed and reduced as in the proof of \cref{app:PE4:lem6}.
The integers $K_{ij}$ are computed exactly, and their greatest common divisor is computed exactly.

(iii) Since $p\nmid B_{\mathrm{exc}}$, there is a pair $(i,j)$ in the list with $p\nmid K_{ij}$.
Then $p$ does not divide $c_i$, $c_j$ or $\operatorname{Res}_z(Q_i,Q_j)$.
The resultant is a combination of $Q_i$ and $Q_j$ with integer polynomial coefficients, so $Q_i$ and $Q_j$ have no common zero in $k$.
Hence one of them, say $Q_i$, does not vanish at $z$, and $z$ is permitted by \cref{app:PE4:lem7}.
By \cref{app:PE4:lem8}(iii) the conclusion holds at the residues of the sample $i$, and the scalar conditions hold because $v_\times$ of the sample divides $c_i$.
\end{proof}

\begin{proposition}\label{app:PE4:prop12}
Put $B=2\,B_{\mathrm{int}}\,B_{\mathrm{exc}}$, a nonzero integer that does not depend on the embedding dimension.
For every prime $p\nmid B$, every algebraically closed field $k$ of characteristic $p$ and every $s\ge6$ divisible by $p$, the transported differential of the layer with an appended coordinate is onto for suitable parameters, and $\mathcal P_{s,3}$ implies $\mathcal P_{s+1,3}$ over $k$.
\end{proposition}

\begin{proof}
The prime $p$ is odd, since $2\mid B$.
Let $z$ be a primitive $r$th root of unity, $r=s-1\ge5$.
We apply \cref{app:PE4:prop9} with $Y$ the plane.
Hypothesis (a) holds by \cref{app:PE4:prop10}(iii), hypothesis (b) by \cref{app:PE4:prop11}(iii), and the polynomial $1-(-t)^r$ does not vanish identically on the plane.
\end{proof}

The integer $B$ is specified by finitely many exact operations on stored polynomials, but it is not evaluated in full, because $\operatorname{Res}_z(R_1,R_2)$ is not expanded, and no factorization of $B$ is used.
So the set of primes that divide $B$ is finite and not determined.
The proposition is a sufficient condition and makes no claim that the primes dividing $B$ are exceptional.
Its proof uses the ceiling of \cref{app:PE4:prop8} only through \cref{app:PE4:prop9}, which turns the rank $39$ at one sample into an open condition on the plane.

\begin{remark}\label{app:PE4:rem3}
The data of \cref{app:PE4:prop10,app:PE4:prop11} are in the following files of the directory \texttt{30\_round76b\_sources} of the source package.
\begin{itemize}
\item \texttt{continuation\_round76\_integer\_interior\_0\_A\_B.json}, nine files.
They contain the reduced numerators and denominators, in the variables $z$ and $l$ for $\lambda$, of the determinants of the interior matrix with $H$ as a variable, for the samples $(3,b)$, $2\le b\le9$, and $(4,2)$.
None of them contains $H$, and only $(3,2),\dots,(3,5)$ are used.
\item \texttt{continuation\_round76\_integer\_generic\_finite.json}.
It contains the polynomials $P$ and the integers $c$ of seven samples, the two polynomials of degree $224$, the integer $C_{\mathrm{int}}$ in hexadecimal notation, and the modulus $103$ at which their coprimality is checked.
\item \texttt{continuation\_round76\_integer\_certificate\_exceptional.json}.
It contains the nine polynomials $Q_i$ with the integers $c_i$, the ten integers $K_{ij}$ with their index pairs, and $B_{\mathrm{exc}}$ in hexadecimal notation.
\end{itemize}
All these computations are exact.
The degrees, the coprimality modulo $103$ and the value of $B_{\mathrm{exc}}$ as the greatest common divisor of the stored $K_{ij}$ can be checked from the files alone; the determinants and the eliminations require the closed formulas for the blocks.
\end{remark}

\subsubsection{What is proved about the inseparable steps}\label{sec:app:PE4:summary}

We collect the results.
The steps of the induction on the third extra cubic row from $s$ to $s+1$ with $s$ divisible by the characteristic are the inseparable steps of \cref{loc:S08:upper}.
For them the three separable constructions of \cref{sec:app:PE3} are not available, and the construction with an appended coordinate replaces them.

\begin{theorem}\label{app:PE4:appended}
Let $p$ be a prime, $k$ an algebraically closed field of characteristic $p$, $s\ge6$ an integer divisible by $p$, $r=s-1$, and $z\in k$ a primitive $r$th root of unity.
Consider the layer with an appended coordinate of \cref{app:PE4:def1}, with parameters $a,b,W\in k$ that satisfy \eqref{eq:PE4:scalar}, \eqref{eq:PE4:cyclic} and $W\ne0$.
\begin{enumerate}[label=(\roman*)]
\item The transported differential of the layer is onto if and only if the matrix $Z$ of \cref{app:PE4:prop1}, with $15r+15$ rows and $15r+18$ columns, is onto.
In mode coordinates $Z$ is the sum of the blocks of the local squarefree construction for the cycle of length $r$ and of the terms of \cref{app:PE4:prop3}, which contain $W$ with the exponents $-1$, $0$, $1$, keep the mode without $W$, lower it by one with $W$ and raise it by one with $W^{-1}$.
\item After the row operations (R1), (R2) the coefficient of $W^0$ is the direct sum of the interior blocks $M_h$, $1\le h\le r-2$, square of size $15$, and of the exceptional block $E_0$ with $45$ rows and $48$ columns; the coefficient of $W^{-1}$ restricted to it is $E_1$.
\item The rank of $E_0$ is at most $43$ at every point with $b=a^2+a+1$ if $p=2$, and at most $39$ at every point if $p$ is odd.
These ceilings are identities over $\F_2(z,a)$ and over $\Q(a,b,z)$, proved by kernel vectors.
\item Let $\rho$ be $43$ or $39$ accordingly.
If all $M_h$ are invertible, $E_0$ has rank $\rho$ and the first jet induced by $E_1$, a map from a kernel of dimension $48-\rho$ to a cokernel of dimension $45-\rho$, that is, of dimension two or six, has rank $45-\rho$ at $(a,b)$, then $Z$ is onto for all but finitely many $W$, and $\mathcal P_{s,3}$ implies $\mathcal P_{s+1,3}$ over $k$.
If the interior blocks are invertible at points of a set $Y$ as in \cref{app:PE4:prop9}, possibly different points for different blocks, and the condition on $E_0$ and $E_1$ holds at some point of $Y$, then they hold together at one point of $Y$ that satisfies the cyclic condition, and the same implication follows.
\item There is a nonzero integer $B=2B_{\mathrm{int}}B_{\mathrm{exc}}$, independent of $s$, such that for every prime $p\nmid B$ the implication $\mathcal P_{s,3}\Rightarrow\mathcal P_{s+1,3}$ holds over $k$ for every $s\ge6$ divisible by $p$.
\end{enumerate}
\end{theorem}

\begin{proof}
(i) is \cref{app:PE4:lem2}, \cref{app:PE4:prop1}(iv) and \cref{app:PE4:prop3}.
(ii) is \cref{app:PE4:prop4} and \cref{app:PE4:def3}.
(iii) is \cref{app:PE4:prop7,app:PE4:prop8}.
(iv) is \cref{app:PE4:prop6,app:PE4:prop9}.
(v) is \cref{app:PE4:prop12}.
\end{proof}

What the theorem leaves open is the following.
For a prime $p$ that divides $B$, and in particular for $p=2$, the hypotheses of (iv) have to be supplied by certificates for the given prime.
In characteristic two they are needed on the curve $b=a^2+a+1$, for the four states of the interior blocks, given by the residues of $r$ modulo $4$ and of $h$ modulo $2$, and for the two states of the exceptional block, given by the residue of $r$ modulo $4$; the curve is defined over $\F_2$, so conjugate samples of a sample on the curve lie on it.
In odd characteristic $p$ they are needed for the interior blocks for all mode residues $H$ and for the single state of the exceptional block.
Such certificates, for $p=2$ and for the odd primes up to $89$, are given in \cref{sec:app:PE5}.
The residues of the old embedding dimension that are treated here are those with $p\mid s$; the other residues are treated by the separable constructions of \cref{sec:app:PE3}.
The theorem does not determine the prime divisors of $B$.
It gives no statement in mixed characteristic: each certificate and each implication holds over one algebraically closed field of characteristic $p$.

\subsection{Certificates without common roots, and the small primes}\label{sec:app:PE5}

This subsection completes the proof of \cref{src:15.5} at the row $g=C_e-e-3$ in positive characteristic.
It proves what is asserted in the paragraphs of \cref{loc:S08:upper} that begin with Fifthly and Sixthly.
There are two main results.
\Cref{app:PE5:gcd} shows that the criterion $\mathcal P_{e,3}$ holds for every $e\ge5$ in every characteristic outside a fixed finite set of primes.
\Cref{app:PE5:primes} shows that it holds for every $e\ge5$ in every characteristic $p\le89$.

The situation is as follows.
The induction of \cref{sec:app:PE1} passes from $\mathcal P_{s,3}$ to $\mathcal P_{s+1,3}$ as soon as one matrix, the transported differential of the new points, is onto.
The constructions of \cref{sec:app:PE3,sec:app:PE4} choose the new points and the leading cubics so that this matrix decomposes into blocks of constant size, one for each character of a cyclic group.
The entries of a block are rational functions of two parameters $a$ and $b$ of the construction, of a primitive root of unity $z$ and of the character $\lambda$.
They depend in addition on the residues, modulo the characteristic, of the length of the cycle and of the index of the character.
It remains to show that all blocks of a step are onto for one common choice of $a$ and $b$.
The number of blocks grows with $s$, and the root $z$ changes with $s$, so a computation at one value of $s$ says nothing about the next one.

For this reason $z$ and $\lambda$ are treated as variables.
For numerical values of $a$ and $b$ the determinant of a block is a rational function of $z$ and $\lambda$.
One shows that the determinants obtained from a few such values have no common zero at any pair $(z,\lambda)$ that can occur in a step.
This is a statement about finitely many polynomials in two variables.
It is proved by resultants and greatest common divisors, and it settles all $s$ in a residue class at once.
We call such a proof a certificate that there is no common root.

The text has five parts.
The first recalls, from \cref{sec:app:PE1,sec:app:PE3,sec:app:PE4}, the blocks and the form of their determinants.
The second describes the certificates over a fixed prime field and proves that they imply the step of the induction.
The third shows how the residue of the index of the character is eliminated, so that one certificate covers all its values.
The fourth proves \cref{app:PE5:gcd}, and the fifth proves \cref{app:PE5:primes}.
The certificates end in exact computations with polynomials over finite fields and over $\Q$.
For each of them we say which objects are computed and what the outcome is, and the remarks at the end of the fourth and of the fifth part name the files of the source package that contain the data.

\subsubsection{The step and its modes}\label{sec:app:PE5:modes}

We fix the notation.
Throughout, $k$ is an algebraically closed field of characteristic $p\ge0$, and $s$ is the old embedding dimension, the number of coordinates before the new coordinate $y$ is inserted.
The transported differential at $s$ is the matrix of \cref{sec:app:PE1} whose surjectivity is the hypothesis of the induction step.
Its rows are the evaluation rows of the new points in the layers $y=1$ and $y=b$.
Its columns are the variations of the new points, the variations of the lower coefficients that involve $y$, and the transported variations.
It depends on the sets $X_1$ and $X_b$, on the parameter $b$ and on the leading cubics $H_j$.

\begin{definition}\label{app:PE5:def1}
We say that the step at $s$ holds over $k$ if the transported differential at $s$ is onto over $k$ for some choice of $X_1$, of $X_b$, of $b$ and of the cubics $H_j$.
\end{definition}

By the transported induction of \cref{sec:app:PE1}, if the step at $s$ holds over $k$ and $\mathcal P_{s,3}$ holds over $k$, then $\mathcal P_{s+1,3}$ holds over $k$.

Four constructions of the data of a step are used.
Each has two parameters $a,b\in k$, and we always write
\[
t=b(a+1)-1 .
\]
The parameter $a$ enters the first layer, which is $X_1=\{0,\ e_i,\ ae_i,\ e_i+e_j\ (i<j)\}$ in all four constructions, and $b$ is the value of $y$ on the second layer.
Each construction has a cycle of length $r$ among the coordinates and a primitive $r$th root of unity $z\in k$.
The second layer contains the points $e_i+te_{i+1}$, where $i$ runs over the cycle, and the interpolation on these points requires
\begin{equation}\label{eq:PE5:cyclic}
1-(-t)^r\ne0 .
\end{equation}
We call \eqref{eq:PE5:cyclic} the cyclic condition.
The first $s$ leading cubics are the cubes $x_i^3$, and the root $z$ enters through the three further leading cubics.

The three constructions of \cref{sec:app:PE3} require that $p$ does not divide $s$.
In them the cycle consists of all coordinates, so that $r=s$, and $X_b$ consists of the points $e_i+te_{i+1}$ and of the point all of whose coordinates are $1$.
We call these constructions separable, as in \cref{loc:S08:upper}.
In the global squarefree construction the three further cubics are the two components of $\sum_i(1,z^i)\,x_i^2\sum_{j\ne i}x_j$ and the elementary symmetric polynomial $\sum_{i<j<l}x_ix_jx_l$.
In the local squarefree construction the third cubic is replaced by $\sum_ix_ix_{i+1}x_{i+2}$, with indices modulo $s$.
In the reciprocal construction the three cubics are the components of $\sum_i(1,z^i,z^{-i})\,x_i^2\sum_{j\ne i}x_j$.
We say global and local for the first two.
The construction of \cref{sec:app:PE4} with an appended coordinate is used when $p$ divides $s$.
It applies the local construction to the first $s-1$ coordinates, so that $r=s-1$, and it treats the last coordinate apart, with one more parameter $W\ne0$.
We say appended construction for short.

The formulas of the constructions contain, besides $a$, $b$ and $z$, the residue of $r$ modulo $p$.
We denote this residue by $N$.
So $N$ is the residue of the old embedding dimension $s$ in the separable constructions, and $N=-1$ in the appended construction.
A character of the cyclic group of order $r$ is given by $\lambda=z^h$ with $0\le h\le r-1$.
We write $H$ for the residue of $h$ modulo $p$ and call it the mode residue.
As in \cref{loc:S08:upper}, the block of a character is called a mode.

Each construction has a quantity $q_*$, the pair scalar.
It is the factor of the pivots of the pair rows that depends on the parameters, and the elimination of these rows requires that it be defined and nonzero.
We call
\begin{equation}\label{eq:PE5:scalar}
a(a-1)(a-2)\,b(b-1)\,t(t-1)(1+t)(1+t-N)\ne0,
\qquad q_*\ \text{defined and nonzero}
\end{equation}
the scalar conditions on the pair $(a,b)$.
The pair scalars are the following.
Put $K=1/(1-a)+2/a$.
For the global construction, in characteristic zero or larger than $3$,
\begin{equation}\label{eq:PE5:qglobal}
\begin{aligned}
f&=-\frac{t\bigl((1-b)+(t-b)\bigr)}{b(b-1)(1+t)},&
c_0&=\Bigl(\frac{N(N-1)}{b}-Nf\Bigr)\frac{1+t}{1+t-N},&
\beta_0&=f-\frac{c_0}{1+t},\\
c_3&=-\frac{N(N-1)(N-2)(1+t)}{6\,b(b-1)(1+t-N)},&
\beta_3&=-\frac{c_3}{1+t},&&\\
R_0&=\frac{-2+c_0+2\beta_0+2(1-1/b)/(1-a)}{1-b},&
R_3&=\frac{c_3+2\beta_3}{1-b},&&\\
T_0&=-\frac{c_0}{b}-R_0,&
T_3&=-\frac{c_3}{b}-R_3,&
q_*&=T_3+\frac{T_0}{aK}.
\end{aligned}
\end{equation}
For the local construction
\begin{equation}\label{eq:PE5:qlocal}
c_3=-\frac{N(1+t)}{b(b-1)(1+t-N)},\qquad
q_*=-\frac{c_3\,(a-1)}{b(1-b)(a+1)} .
\end{equation}
Since $1+t=b(a+1)$ and $N\ne0$ in $k$, the first condition of \eqref{eq:PE5:scalar} implies the second one in the local construction.
The appended construction has the pair scalar \eqref{eq:PE5:qlocal} of its cycle and a second scalar for the pairs that contain the appended coordinate,
\begin{equation}\label{eq:PE5:qcross}
q_\times=-\frac{c_3}{b}-\frac{\beta_3}{1-b}=\frac{c_3\,(t+1-a)}{(1+t)(1-b)},\qquad \beta_3=-\frac{c_3}{1+t},
\end{equation}
with $c_3$ as in \eqref{eq:PE5:qlocal}.
The second expression follows from $b-(1+t)(1-b)=b(t+1-a)$.
For the appended construction the scalar conditions are \eqref{eq:PE5:scalar} for the cycle together with $q_\times\ne0$, that is, $t+1-a\ne0$.
For the reciprocal construction the pair scalar depends on $z$.
Put
\[
f(v)=-\frac{t\bigl((1-b)+(t-b)v\bigr)}{b(b-1)(1+tv)},\qquad
c_0=\Bigl(\frac{N(N-1)}{b}-Nf(1)\Bigr)\frac{1+t}{1+t-N},
\]
let $u$ be the vector with the three components $1$, let $c$ be the vector with the components $c_0,0,0$, and let $\beta$ be the vector with the components $f(1)-c_0/(1+t)$, $f(z)$, $f(z^{-1})$.
We index the three components of a vector by $0$, $+$, $-$.
With
\[
r_c=\frac{c}{1-b},\qquad r_b=\frac{-u+\beta+(1-1/b)\,u/(1-a)}{1-b},\qquad t_c=-\frac cb-r_c,\qquad t_2=-r_b
\]
the pair scalar of the reciprocal construction is
\begin{equation}\label{eq:PE5:qrec}
q_*=(t_2)_++(t_2)_--(t_c)_0-2\,(t_2)_0 .
\end{equation}
Its poles in $z$ are the zeros of $1+tz$, from $f(z)$, and of $z+t$, from $f(z^{-1})$.

\Cref{tab:PE5:blocks} lists the modes of the four constructions.
A mode is called general if it is one of the modes with $1\le h\le r-2$, or with $2\le h\le r-2$ for the reciprocal construction, and special otherwise.
The special modes are the zero mode $h=0$, the last mode $h=r-1$ and, for the reciprocal construction, the first mode $h=1$.
In the appended construction the modes with $1\le h\le r-2$ give the interior blocks, and the remaining two modes are combined with the rows and columns of the appended coordinate into the exceptional block.
The table also lists, for each mode, a set of polynomials that we call its masks, and the pole factors.

\begin{table}[ht]
\centering
\small
\begin{tabular}{@{}llll@{}}
\toprule
construction & mode & block & masks\\
\midrule
global & general, $1\le h\le s-2$ & $9\times9$ & $z,\ z-1,\ \lambda,\ \lambda-1,\ z\lambda-1$\\
($p=0$ or $p>3$) & zero & $13\times16$ & $z,\ z-1$\\
 & last & $11\times11$ & $z,\ z-1$\\
\midrule
reciprocal & general, $2\le h\le s-2$ & $9\times9$ & $z,\ z\pm1,\ \lambda,\ \lambda-1,\ \lambda-z,\ z\lambda-1$\\
($s$ odd) & zero & $11\times14$ & $z,\ z\pm1$\\
 & first, last & $11\times11$ & $z,\ z\pm1$\\
\midrule
local & general, $1\le h\le s-2$ & $15\times15$ & $z,\ z\pm1,\ z^2+z+1,\ z^2+1,\ \lambda,\ \lambda-1,\ z\lambda-1$\\
($s\ge5$) & zero & $19\times22$ & $z,\ z\pm1,\ z^2+z+1,\ z^2+1$\\
 & last & $17\times17$ & $z,\ z\pm1,\ z^2+z+1,\ z^2+1$\\
\midrule
appended & interior, $1\le h\le r-2$ & $15\times15$ & as for the local general modes\\
($p\mid s$, $r=s-1\ge5$) & exceptional & $45\times48$ & as for the local special modes\\
\bottomrule
\end{tabular}
\caption{The modes of the four constructions.
The first three constructions require $p\nmid s$ and have $r=s$.
The exceptional block consists of two matrices $E_0$ and $E_1$.
The pole factor is $1+tz$ for every mode, and in addition $z+t$ for the reciprocal construction.}
\label{tab:PE5:blocks}
\end{table}

The next two statements collect what we use from \cref{sec:app:PE3,sec:app:PE4}.
They are proved there.

\begin{proposition}\label{app:PE5:prop1}
Let $s\ge3$ be an integer that is not divisible by $p$, let $z\in k$ be a primitive $s$th root of unity, and consider one of the three separable constructions under its hypothesis in \cref{tab:PE5:blocks}.
\begin{enumerate}[label=(\roman*)]
\item For each $h$ with $0\le h\le s-1$ there is a matrix $M_h$, the block of the mode of $\lambda=z^h$, of the size given in the table.
It is obtained from a matrix of rational functions of $a$, $b$, $z$, $\lambda$ with coefficients in the prime field by the substitution $\lambda=z^h$; for a special mode the variable $\lambda$ does not occur.
This matrix of rational functions depends on $s$ and $h$ only through the kind of the mode and through finitely many residues, which we call the state of the mode.
For the global construction in characteristic $p>3$ and for the local construction in characteristic $p>2$ the state of a general mode is the pair $(N,H)$, and the state of a special mode is $N$.
For the reciprocal construction in odd characteristic the state of a general mode consists of $N$, of $H$ and of the parity of $h$, and the state of a special mode is $N$.
For the reciprocal construction in characteristic two the state of a general mode consists of the residues of $s$ and of $h$ modulo $4$, and the state of a special mode is the residue of $s$ modulo $4$.
\item Let $a$ and $b$ be elements of $k$ that satisfy the first condition of \eqref{eq:PE5:scalar}, and also the second one if the construction is the global or the local one.
After the substitution of these values, every entry of the matrix of rational functions in (i) is a quotient of two polynomials in $z$ and $\lambda$ whose denominator is a product of powers of the masks of the mode and of the pole factors.
In the reciprocal construction, where $q_*$ is a rational function of $z$, the denominator may contain in addition powers of the numerator and of the denominator of $q_*$.
\item Let $(a,b)\in k^2$ satisfy the scalar conditions and the cyclic condition \eqref{eq:PE5:cyclic}, and suppose that every block $M_h$, evaluated at $(a,b)$, has full row rank.
For the zero mode of the global construction this is required of the submatrix formed by the first $13$ columns.
Then the transported differential of the construction with the parameters $a$, $b$ is onto, and the step at $s$ holds over $k$.
\item For the global and the local construction the matrices in (i) come from characteristic zero in the following sense.
There is a matrix with entries in $\Q(a,b,n,h,z,\lambda)$, where $n$ and $h$ are two further variables, with the following two properties.
Its entries lie in the ring generated over $\Z[1/6]$ by $a$, $b$, $n$, $h$, $z$, $\lambda$ and by the inverses of $a$, $a-1$, $a-2$, $b$, $b-1$, $t$, $t-1$, $1+t$, $1+t-n$, of the masks, of the pole factor and of the pair scalar $q_*$.
For every prime $p>3$ the matrix of rational functions in (i) is obtained from it by reduction modulo $p$ and the substitution $n=N$, $h=H$.
Here $q_*$ is given by \eqref{eq:PE5:qglobal} or \eqref{eq:PE5:qlocal} with $n$ in the place of $N$; by these formulas $q_*$ itself lies in the ring generated by the other elements of the list.
\end{enumerate}
\end{proposition}

\begin{proposition}\label{app:PE5:prop2}
Let $p$ be a prime, let $s\ge6$ be divisible by $p$, put $r=s-1$, let $z\in k$ be a primitive $r$th root of unity, and consider the appended construction.
\begin{enumerate}[label=(\roman*)]
\item For each $h$ with $1\le h\le r-2$ there is a square matrix $M_h$ of size $15$, the interior block of $\lambda=z^h$, and there are two matrices $E_0$ and $E_1$ with $45$ rows and $48$ columns, which form the exceptional block.
The interior blocks are obtained from a matrix of rational functions of $a$, $b$, $z$, $\lambda$ with coefficients in $\F_p$ by the substitution $\lambda=z^h$, and $E_0$, $E_1$ are matrices of rational functions of $a$, $b$, $z$ with coefficients in $\F_p$.
For odd $p$ the matrix of the interior blocks depends on $r$ and $h$ only through the mode residue $H$, and $E_0$, $E_1$ do not depend on $r$.
For $p=2$ the matrix of the interior blocks depends on $r$ and $h$ through the residue of $r$ modulo $4$ and the residue of $h$ modulo $2$, and $E_0$, $E_1$ depend on the residue of $r$ modulo $4$.
We call these residues the state of the block.
\item Let $a$ and $b$ be elements of $k$ that satisfy the scalar conditions of the appended construction.
After the substitution of these values, every entry of the matrices in (i) is a quotient of two polynomials in $z$ and $\lambda$ whose denominator is a product of powers of the masks and of $1+tz$.
\item Let $\rho=43$ if $p=2$ and $\rho=39$ if $p$ is odd.
Let $(a,b)\in k^2$ satisfy the scalar conditions and the cyclic condition $1-(-t)^r\ne0$.
Suppose that every interior block $M_h$ is invertible at $(a,b)$, that $E_0$ has rank $\rho$ at $(a,b,z)$, and that the map from the kernel of $E_0$ to the cokernel of $E_0$ which sends a vector $v$ to the class of $E_1v$ has rank $45-\rho$.
Then the transported differential of the construction is onto for some value of $W$, and the step at $s$ holds over $k$.
\item If $p$ is odd, the rank of $E_0$ is at most $39$ at every point $(a,b,z)$ at which its entries are defined.
If $p=2$, the rank of $E_0$ is at most $43$ at every point $(a,b,z)$ with $b=a^2+a+1$ at which its entries are defined.
\item For odd $p$ the matrices in (i) come from characteristic zero as in \cref{app:PE5:prop1}(iv), with $n=-1$.
There are a matrix with entries in $\Q(a,b,h,z,\lambda)$ and two matrices with entries in $\Q(a,b,z)$ whose entries lie in the ring generated over $\Z[1/2]$ by $a$, $b$, $h$, $z$, $\lambda$ and by the inverses of $a$, $a-1$, $a-2$, $b$, $b-1$, $t$, $t-1$, $1+t$, $2+t$, $t+1-a$, of the masks and of $1+tz$, and from which the matrices in (i) are obtained by reduction modulo $p$ and the substitution $h=H$.
The rank of the matrix that reduces to $E_0$ is at most $39$ over $\Q(a,b,z)$.
\end{enumerate}
\end{proposition}

We call the map in (iii) the first jet induced by $E_1$.
The numbers $43$ and $39$ in (iv) are the rank ceilings of \cref{loc:S08:upper}.

\begin{definition}\label{app:PE5:def2}
Consider a mode of one of the four constructions.
A point $(z_0,\lambda_0)\in k^2$, or a point $z_0\in k$ when the mode has no variable $\lambda$, is called permitted for the mode if none of the masks of the mode vanishes at it.
\end{definition}

The masks are chosen so that the roots of unity that occur in a step are permitted.

\begin{lemma}\label{app:PE5:lem0}
In the situation of \cref{app:PE5:prop1} or of \cref{app:PE5:prop2} let $h$ be the index of a general mode or of an interior block.
Then the point $(z,z^h)$ is permitted for this mode.
The point $z$ is permitted for every special mode and for the exceptional block.
\end{lemma}

\begin{proof}
The element $z$ has order $r$ in the multiplicative group of $k$, where $r=s$ or $r=s-1$.
In the global construction $r\ge3$, hence $z\ne0$ and $z\ne1$.
In the reciprocal construction $r$ is odd and at least $3$, hence in addition $z\ne-1$.
In the local and in the appended construction $r\ge5$.
A root of one of the polynomials $z-1$, $z+1$, $z^2+z+1$, $z^2+1$ satisfies $z^2=1$, $z^3=1$ or $z^4=1$, so its order is at most $4$, in every characteristic.
Hence $z$ is not a root of these polynomials.

Let $\lambda=z^h$.
Then $\lambda\ne0$.
We have $\lambda=1$ only if $r$ divides $h$, $z\lambda=1$ only if $r$ divides $h+1$, and $\lambda=z$ only if $r$ divides $h-1$.
For $1\le h\le r-2$ the first two cases are excluded, and for $2\le h\le r-2$ the third one is excluded as well.
\end{proof}

\subsubsection{Detectors and certificates over a prime field}\label{sec:app:PE5:method}

In this part $p$ is a prime and $k$ is an algebraic closure of $\F_p$.
This is no restriction.
If the transported differential at $s$ is onto for data with coordinates in $k$, it is onto over every field that contains $k$, and the same holds for the criterion $\mathcal P_{e,3}$.
So the step at $s$ and the criterion hold over every algebraically closed field of characteristic $p$ as soon as they hold over $k$.

We fix one of the four constructions and a state of one of its modes.
A certificate for this state is a finite computation which proves that, at every permitted point, the block of the state is onto for some numerical value of the parameters.
It has three ingredients.
The first is a polynomial, the detector, whose nonvanishing at a point implies that the block is defined and invertible there.
The second is a device that allows parameters in an extension of $\F_p$ while all polynomials keep their coefficients in $\F_p$.
The third is a criterion, in terms of resultants and greatest common divisors, for finitely many polynomials to have no common permitted zero.
We describe them in turn, for a general or special mode of a separable construction and for an interior block, and afterwards for the exceptional block.

By \cref{app:PE5:prop1}(i) and \cref{app:PE5:prop2}(i), the block of the state is a matrix $M$ of rational functions of $a$, $b$, $z$, $\lambda$ with coefficients in $\F_p$.
The zero modes and the exceptional block have more columns than rows.
For a zero mode a set of as many columns as there are rows is selected for each sample, and the determinant below is that of the corresponding square submatrix; in the global construction these are always the first $13$ columns.

\begin{definition}\label{app:PE5:def3}
A sample is a pair $(a,b)$ of elements of a finite field $F\supseteq\F_p$ that satisfies the scalar conditions of the construction, with $N$ the residue that belongs to the state.
In the reciprocal construction only the first condition of \eqref{eq:PE5:scalar} is required of a sample.
Let $M_{a,b}$ be the matrix over $F(z,\lambda)$, or over $F(z)$ if the mode has no variable $\lambda$, that is obtained from $M$ by the substitution of the sample and, for a zero mode, by the selection of columns.
A detector of the sample is a polynomial
\[
\Delta=P\cdot D\cdot\pi ,
\]
where $P$ and $D\ne0$ are polynomials with coefficients in $F$ such that $\det M_{a,b}=P/D$, and where $\pi$ is the product of the pole factors of the mode.
In the reciprocal construction $\pi$ contains in addition the numerator and the denominator of the pair scalar $q_*$ of \eqref{eq:PE5:qrec}.
The stripped detector is the polynomial that remains when $\Delta$ is divided by each mask of the mode as often as possible.
\end{definition}

The fraction $P/D$ need not be in lowest terms.
The factor $D$ is kept in the detector on purpose.
It ensures that a point where the detector does not vanish is not a pole of the determinant, and the factor $\pi$ ensures that it is not a pole of an entry that has cancelled in the determinant.

\begin{lemma}\label{app:PE5:lem1}
Let $\Delta$ be a detector of a sample $(a,b)$, and let $(z_0,\lambda_0)$ be a permitted point of $k^2$ at which the stripped detector does not vanish.
Then all entries of $M_{a,b}$ are defined at $(z_0,\lambda_0)$, and the matrix of their values is invertible.
In particular the block of the state has full row rank at the parameters $(a,b)$ and at the point $(z_0,\lambda_0)$.
\end{lemma}

\begin{proof}
The detector is the product of the stripped detector and of masks.
The masks do not vanish at a permitted point, so $\Delta(z_0,\lambda_0)\ne0$.
Hence $P$, $D$ and $\pi$ do not vanish at $(z_0,\lambda_0)$.
In the reciprocal construction this includes the numerator and the denominator of $q_*$, so that $q_*$ is defined and nonzero at $z_0$.
By \cref{app:PE5:prop1}(ii) and \cref{app:PE5:prop2}(ii) the denominators of the entries of $M_{a,b}$ are products of powers of masks, of pole factors and, in the reciprocal construction, of the numerator and the denominator of $q_*$.
None of these vanishes at $(z_0,\lambda_0)$.
So the entries lie in the local ring of the point, and evaluation at the point is a ring homomorphism on this local ring.
It carries $\det M_{a,b}=P/D$ to the determinant of the matrix of values, which is therefore $P(z_0,\lambda_0)/D(z_0,\lambda_0)\ne0$.
\end{proof}

The samples that work are usually not defined over $\F_p$, because a small prime field has too few elements.
Let $F=\F_p(u)$ be a finite field of degree $\kappa$ over $\F_p$.
Every polynomial $\Delta$ with coefficients in $F$ can be written in one way as
\[
\Delta=\sum_{j=0}^{\kappa-1}u^j\,\Delta_j
\]
with polynomials $\Delta_j$ that have coefficients in $\F_p$.
We call the $\Delta_j$ the components of $\Delta$.
For an automorphism $\sigma$ of $F$ we write $\sigma\Delta$ for the polynomial obtained by applying $\sigma$ to the coefficients of $\Delta$.
We fix an embedding of $F$ into $k$.

\begin{lemma}\label{app:PE5:lem2}
Let $\Delta$ be a polynomial in $z$ and $\lambda$ with coefficients in $F$, and let $(z_0,\lambda_0)\in k^2$.
If $(\sigma\Delta)(z_0,\lambda_0)=0$ for every automorphism $\sigma$ of $F$, then every component of $\Delta$ vanishes at $(z_0,\lambda_0)$.
\end{lemma}

\begin{proof}
The automorphisms of $F$ are the powers $\varphi^i$, $0\le i<\kappa$, of the Frobenius map $\varphi$.
The components have coefficients in $\F_p$, which $\varphi$ fixes, so
\[
(\varphi^i\Delta)(z_0,\lambda_0)=\sum_{j=0}^{\kappa-1}\bigl(\varphi^i(u)\bigr)^j\,\Delta_j(z_0,\lambda_0),\qquad 0\le i<\kappa .
\]
The matrix with the entries $(\varphi^i(u))^j$ is the Vandermonde matrix of the elements $\varphi^i(u)$.
These $\kappa$ elements are distinct, since $u$ generates $F$ over $\F_p$ and is therefore fixed by no automorphism other than the identity.
The matrix is thus invertible, and if the left sides vanish for all $i$, then $\Delta_j(z_0,\lambda_0)=0$ for all $j$.
\end{proof}

The lemma does not use the norm of $\Delta$, which vanishes as soon as one conjugate does.
It says that a point at which one component is nonzero is a point at which one conjugate of $\Delta$ is nonzero.

\begin{definition}\label{app:PE5:def4}
A certificate for the state consists of finitely many samples over a finite field $F$, of a detector of each sample, and of a proof that the stripped components of these detectors have no common permitted zero in $k^2$.
Here the stripped components are the nonzero components of the detectors, each divided by every mask as often as possible.
\end{definition}

\begin{lemma}\label{app:PE5:lem3}
Suppose that the state has a certificate with the samples $(a_1,b_1),\dots,(a_m,b_m)$.
Then for every permitted point $(z_0,\lambda_0)\in k^2$ there are an index $i$ and an automorphism $\sigma$ of $F$ such that the block of the state is defined and has full row rank at the parameters $(\sigma a_i,\sigma b_i)$ and at the point $(z_0,\lambda_0)$.
The pair $(\sigma a_i,\sigma b_i)$ satisfies the scalar conditions of the construction; in the reciprocal construction, $q_*$ is defined and nonzero at $z_0$ for this pair.
\end{lemma}

\begin{proof}
Let $\Delta^{(i)}$ be the detector of the $i$th sample.
By the certificate some stripped component of some $\Delta^{(i)}$ does not vanish at $(z_0,\lambda_0)$.
The component itself is the product of the stripped component and of masks, so it does not vanish either.
By \cref{app:PE5:lem2} there is an automorphism $\sigma$ with $(\sigma\Delta^{(i)})(z_0,\lambda_0)\ne0$.

The matrix $M$ has coefficients in $\F_p$.
Hence $M_{\sigma a_i,\sigma b_i}$ is obtained from $M_{a_i,b_i}$ by applying $\sigma$ to the coefficients, and the same holds for its determinant, for the pole factors and for $q_*$.
The scalar conditions are preserved by $\sigma$.
So $(\sigma a_i,\sigma b_i)$ is a sample and $\sigma\Delta^{(i)}$ is one of its detectors.
It does not vanish at the permitted point $(z_0,\lambda_0)$, so its stripped form does not vanish there, and \cref{app:PE5:lem1} applies.
\end{proof}

We turn to the criteria.
For two polynomials $f$ and $g$ in $z$ and $\lambda$, of degrees $d_f$ and $d_g$ in $\lambda$ and not both of degree zero, the resultant $\operatorname{Res}_\lambda(f,g)$ is the determinant of the Sylvester matrix of size $d_f+d_g$.
The rows of this matrix are the coefficient vectors, with respect to $\lambda^{d_f+d_g-1},\dots,\lambda,1$, of the polynomials $\lambda^if$ with $0\le i<d_g$ and $\lambda^jg$ with $0\le j<d_f$.
The resultant is a polynomial in $z$.
When $d_f=0$ it equals $f^{d_g}$.

\begin{lemma}\label{app:PE5:lem4}
Let $F_1,\dots,F_m$ be nonzero polynomials in $z$ and $\lambda$ with coefficients in $\F_p$.
\begin{enumerate}[label=(\roman*)]
\item If one of the $F_i$ is a constant, the $F_i$ have no common zero.
\item Let $\mathcal R$ be a finite set of polynomials in $z$, each of which is one of the $F_i$ that does not contain $\lambda$, or the greatest common divisor of two such $F_i$, or a resultant $\operatorname{Res}_\lambda(F_i,F_j)$ of two of the polynomials that are not both free of $\lambda$.
Let $G$ be the greatest common divisor of $\mathcal R$.
If $G\ne0$ and if $G$ becomes a constant after division by the masks in the variable $z$, each as often as possible, then the $F_i$ have no common permitted zero.
\item Let $\mu$ be the product of the masks, and let $v$ be a further variable.
If $1$ lies in the ideal generated by $F_1,\dots,F_m$ and $v\mu-1$ in the polynomial ring in $v$, $z$, $\lambda$ over $\F_p$, then the $F_i$ have no common permitted zero.
\item If the $F_i$ do not contain $\lambda$ and their greatest common divisor is a constant, they have no common zero.
\end{enumerate}
\end{lemma}

\begin{proof}
(i) and (iv) are clear; in (iv) the greatest common divisor is a combination of the $F_i$ with polynomial coefficients.

(ii) Let $(z_0,\lambda_0)$ be a common zero of the $F_i$.
Every element of $\mathcal R$ vanishes at $z_0$.
For an $F_i$ without $\lambda$ and for a greatest common divisor of two such this is immediate.
For a resultant, let $S(z)$ be the Sylvester matrix of $F_i$ and $F_j$ and let $w$ be the column vector with the entries $\lambda_0^{d-1},\dots,\lambda_0,1$, where $d$ is the size of $S$.
The entries of $S(z_0)w$ are the values at $(z_0,\lambda_0)$ of the polynomials $\lambda^lF_i$ and $\lambda^lF_j$ that define the rows.
They are zero, and $w\ne0$, so $\det S(z_0)=0$.
Hence $G(z_0)=0$.
By hypothesis $G$ is a nonzero constant times a product of masks in $z$.
So a mask vanishes at $z_0$, and the point is not permitted.

(iii) Write $1=\sum_iA_iF_i+A\,(v\mu-1)$.
At a common permitted zero $(z_0,\lambda_0)$ we may substitute $v=1/\mu(z_0,\lambda_0)$.
The right side becomes zero, a contradiction.
\end{proof}

In (ii) one is free to use only some of the pairs.
A polynomial without $\lambda$ is used directly and not through a resultant with another polynomial without $\lambda$, which is not defined.
The special modes and the exceptional block have detectors in the one variable $z$, and their certificates use (iv), applied after the masks have been removed, or (i).
Criterion (iii) serves when the resultants of (ii) do not suffice.

The resultants and the determinants $P/D$ of \cref{app:PE5:def3} must be known as polynomials, and not at sample points only.
They are obtained by interpolation from all points of a grid whose size is dictated by a bound on the degrees.
The next lemma states why this is exact.

\begin{lemma}\label{app:PE5:lem5}
Let $F$ be a finite field.
\begin{enumerate}[label=(\roman*)]
\item Let $A$ be a square matrix whose entries are polynomials in $z$ and $\lambda$ over $F$.
Let $d_z$ be the sum, over the rows of $A$, of the largest degree in $z$ of an entry of the row, and define $d_\lambda$ in the same way.
Then $\det A$ has degree at most $d_z$ in $z$ and at most $d_\lambda$ in $\lambda$.
Let $F'\supseteq F$ be a finite field with more than $\max(d_z,d_\lambda)$ elements and let $X,Y\subseteq F'$ be sets of $d_z+1$ and $d_\lambda+1$ elements.
Then $\det A$ is the only polynomial of degree at most $d_z$ in $z$ and at most $d_\lambda$ in $\lambda$ that takes the value $\det A(x,y)$ at every point $(x,y)$ of the grid $X\times Y$.
\item Let $f$ and $g$ be polynomials in $z$ and $\lambda$ over $F$ of degrees $d_f$ and $d_g$ in $\lambda$, not both zero.
Then $\operatorname{Res}_\lambda(f,g)$ has degree at most $d=d_g\deg_zf+d_f\deg_zg$ in $z$, and it is the only polynomial of degree at most $d$ that takes the values of the Sylvester determinant at $d+1$ given points of an extension of $F$.
\end{enumerate}
\end{lemma}

\begin{proof}
(i) The determinant is a sum of products of entries, one from each row, and the degree of such a product is at most the sum of the largest degrees in the rows.
If a polynomial $B$ of degree at most $d_z$ in $z$ and at most $d_\lambda$ in $\lambda$ vanishes on $X\times Y$, then for each $y\in Y$ the polynomial $B(z,y)$ has degree at most $d_z$ and $d_z+1$ zeros, so it is zero.
Each coefficient of $B$ with respect to $z$ is then a polynomial in $\lambda$ of degree at most $d_\lambda$ that vanishes on $Y$, so it is zero.
Applied to the difference of two polynomials with the same values on the grid, this gives uniqueness.

(ii) The Sylvester matrix has $d_g$ rows whose entries have degree at most $\deg_zf$ in $z$ and $d_f$ rows whose entries have degree at most $\deg_zg$.
The bound follows as in (i), and a polynomial of degree at most $d$ with $d+1$ zeros is zero.
\end{proof}

The determinant of a matrix of rational functions is computed from (i) after each row has been multiplied by the least common multiple $\delta_i$ of the denominators of its entries, and $P/D$ is the interpolated polynomial divided by the product of the $\delta_i$.
The interpolation inverts the Vandermonde matrices of $X$ and of $Y$.
The coefficients of the result lie in $F$, although the grid lies in $F'$.
In (ii) the interpolation is done by divided differences.
In both cases the field $F'$ contains $F$ and has enough elements for the full grid.
No value at a point outside a field that contains the coefficients is used, and no identity between polynomials is inferred from fewer points than the degree bound requires.

It remains to pass from certificates to one common parameter.
A certificate provides, for each mode of a step, some numerical parameters at which the block of the mode is onto.
These parameters depend on the mode, and they need not satisfy the cyclic condition.
The step requires one pair $(a,b)$ for all modes.
Such a pair exists because each condition holds on a nonempty open set of parameters.

\begin{lemma}\label{app:PE5:lem6}
Let $s\ge3$ be prime to $p$, let $z\in k$ be a primitive $s$th root of unity, and consider a separable construction under its hypothesis in \cref{tab:PE5:blocks}.
Suppose that for every $h$ with $0\le h\le s-1$ there is a pair $(a_h,b_h)\in k^2$ that satisfies the scalar conditions and at which the block $M_h$ is defined and has full row rank; for the zero mode of the global construction we mean the submatrix of the first $13$ columns.
Then there is a pair $(a,b)\in k^2$ that satisfies the scalar conditions and the cyclic condition \eqref{eq:PE5:cyclic} and at which every $M_h$ has full row rank.
Consequently the step at $s$ holds over $k$.
\end{lemma}

\begin{proof}
After the substitution of $z$ and of $\lambda=z^h$, the entries of $M_h$ are rational functions of $a$ and $b$ over $k$ that are defined at $(a_h,b_h)$.
Some maximal minor of $M_h$ is nonzero at $(a_h,b_h)$.
Let $U_h\subseteq k^2$ be the set of pairs at which the scalar conditions hold, the entries of $M_h$ are defined and this minor is nonzero.
The scalar conditions say that certain polynomials in $a$ and $b$ do not vanish, namely the product in \eqref{eq:PE5:scalar} and the numerator and the denominator of $q_*$.
So $U_h$ is the complement of the zero set of finitely many polynomials, and it contains $(a_h,b_h)$.
It is a nonempty open subset of the plane in the Zariski topology.
The pairs that satisfy the cyclic condition also form a nonempty open set: the polynomial $1-(-t)^s$ in $a$ and $b$ takes the value $1$ at $(a,b)=(0,1)$, where $t=0$.
The plane is irreducible, so these $s+1$ nonempty open sets have a common point $(a,b)$.
At this point \cref{app:PE5:prop1}(iii) applies.
\end{proof}

The hypothesis of the lemma is what the certificates provide.
For every mode the point $(z,z^h)$, or the point $z$, is permitted by \cref{app:PE5:lem0}.
If each state that occurs among the modes of the step has a certificate, \cref{app:PE5:lem3} gives the pairs $(a_h,b_h)$.
In the reciprocal construction the conclusion of \cref{app:PE5:lem3} includes that $q_*$ is defined and nonzero at $z$ for the pair $(a_h,b_h)$, so that the scalar conditions hold in full.

We come to the appended construction.
Its interior blocks are treated like the modes of a separable construction.
The exceptional block is different, because the hypothesis of \cref{app:PE5:prop2}(iii) is not that a determinant is nonzero.
It asks for a rank that is smaller than the number of rows, together with a condition on the first jet.
A condition of this kind does not in general hold on an open set.
The rank ceiling of \cref{app:PE5:prop2}(iv) is what makes it open.

The detector of the exceptional block is defined as follows.
Let $(a,b)$ be a sample over a finite field $F$ and let $\rho$ be as in \cref{app:PE5:prop2}(iii).
Perform Gaussian elimination on $E_0$ over the field $F(z)$, with exchanges of rows and of columns, and apply the same row operations and the same exchanges of columns to $E_1$.
Each step divides a row by a pivot and subtracts multiples of this row from the rows below it.
Suppose that the elimination ends after $\rho$ steps, that is, after $\rho$ steps the remaining $45-\rho$ rows of the transformed matrix $E_0$ are zero.
Then $E_0$ has rank $\rho$ over $F(z)$.
For each of the last $48-\rho$ columns, back substitution in the first $\rho$ rows gives a vector of the kernel of the transformed $E_0$ which has the entry $1$ in this column and the entry $0$ in the other columns among the last $48-\rho$.
Let $J$ be the matrix with $45-\rho$ rows and $48-\rho$ columns whose entries are the products of the last $45-\rho$ rows of the transformed $E_1$ with these vectors.
It represents the first jet induced by $E_1$ over $F(z)$.
Suppose that $J$ has rank $45-\rho$, and that this is shown by a second elimination with $45-\rho$ pivots or by a nonzero minor of size $45-\rho$.

\begin{definition}\label{app:PE5:def5}
In this situation the detector of the sample for the exceptional block is the least common multiple of the following polynomials in $z$: the denominators of all entries of $E_0$ and $E_1$ at the sample; the numerators and the denominators of the $\rho$ pivots; the numerators and the denominators of the pivots of $J$, or of the chosen minor of $J$; the numerator and the denominator of $q_\times$; and $1+tz$.
A sample for which the elimination of $E_0$ does not end after $\rho$ steps, or for which $J$ has smaller rank, has no detector and is not used.
\end{definition}

\begin{lemma}\label{app:PE5:lem7}
Let $\Delta$ be the detector of a sample $(a,b)$ for the exceptional block and let $z_0\in k$ be a permitted point with $\Delta(z_0)\ne0$.
Then $E_0$ and $E_1$ are defined at $(a,b,z_0)$, the rank of $E_0$ there is $\rho$, and the first jet induced by $E_1$ there has rank $45-\rho$.
\end{lemma}

\begin{proof}
The original denominators do not vanish at $z_0$, so the two matrices are defined there.
Every quantity that occurs in the elimination is obtained from the original entries by additions, multiplications and divisions by pivots.
The pivots are defined and nonzero at $z_0$.
So the whole elimination can be carried out in the local ring of $z_0$ and specializes to an elimination of the matrix $E_0(z_0)$ with $\rho$ nonzero pivots.
The remaining rows are zero as rational functions, hence zero at $z_0$.
Therefore $E_0(z_0)$ has rank $\rho$, the specialized vectors form a basis of the kernel of the transformed matrix, and the specialization of $J$ represents the first jet at $z_0$.
Its pivots, or its chosen minor, are defined and nonzero at $z_0$, so it has rank $45-\rho$.
\end{proof}

A certificate for a state of the exceptional block consists of samples that have detectors and of a proof, by \cref{app:PE5:lem4}(i) or (iv), that the stripped components of these detectors have no common zero.
As in \cref{app:PE5:lem3}, it implies that for every permitted $z_0$ the conclusion of \cref{app:PE5:lem7} holds at $z_0$ for a conjugate of one of the samples.
Indeed the elimination for the conjugate sample is the conjugate of the elimination, and its detector is the conjugate of the detector.

\begin{lemma}\label{app:PE5:lem8}
Let $p$ divide $s$, let $r=s-1\ge5$, and let $z\in k$ be a primitive $r$th root of unity.
Let $Y\subseteq k^2$ be the plane if $p$ is odd, and the curve $b=a^2+a+1$ if $p=2$.
Suppose that for every $h$ with $1\le h\le r-2$ there is a point of $Y$ that satisfies the scalar conditions of the appended construction and at which the interior block $M_h$ is defined and invertible.
Suppose further that there is a point $y_0$ of $Y$ that satisfies the scalar conditions and at which $E_0$ and $E_1$ are defined, $E_0$ has rank $\rho$ and the first jet induced by $E_1$ has rank $45-\rho$.
Then there is a point of $Y$ at which all these conditions hold together with the cyclic condition $1-(-t)^r\ne0$.
Consequently the step at $s$ holds over $k$.
\end{lemma}

\begin{proof}
The set $Y$ is an irreducible variety; in the case $p=2$ it is the image of the line under $a\mapsto(a,a^2+a+1)$.
As in the proof of \cref{app:PE5:lem6}, the points of $Y$ at which the scalar conditions hold and a given interior block is defined and invertible form an open subset $U_h$ of $Y$, which is nonempty by hypothesis.
The cyclic condition defines an open subset that contains the point $(a,b)=(0,1)$ of $Y$, where $t=0$.

We show that the conditions on the exceptional block hold on a nonempty open subset of $Y$.
Substitute the root $z$ in $E_0$ and $E_1$.
Their entries become rational functions on $Y$ that are defined at $y_0$.
Since $E_0(y_0)$ has rank $\rho$, some square submatrix $A$ of $E_0$ of size $\rho$ has a determinant that does not vanish at $y_0$.
Let $V\subseteq Y$ be the open set of the points at which the scalar conditions hold, all entries of $E_0$ and $E_1$ are defined and $\det A\ne0$.
After a permutation of rows and columns we write
\[
E_0=\begin{pmatrix}A&B\\ C&D\end{pmatrix},\qquad
P=\begin{pmatrix}A^{-1}&0\\ -CA^{-1}&I\end{pmatrix},\qquad
Q=\begin{pmatrix}I&-A^{-1}B\\ 0&I\end{pmatrix},
\]
so that
\[
PE_0Q=\begin{pmatrix}I&0\\ 0&S\end{pmatrix},\qquad S=D-CA^{-1}B .
\]
The entries of $P$, $Q$ and $S$ are rational functions on $Y$ that are defined on $V$, and $P$ and $Q$ are invertible at every point of $V$.
By the rank ceiling of \cref{app:PE5:prop2}(iv) the rank of $E_0$ is at most $\rho$ at every point of $V$.
Hence $S$ vanishes at every point of $V$.
A rational function on the irreducible variety $Y$ that vanishes on a nonempty open set is zero, so $S=0$.
Therefore, at every point of $V$, the matrix $E_0$ has rank $\rho$, its kernel is spanned by the last $48-\rho$ columns of $Q$, and the projection to the last $45-\rho$ coordinates after multiplication by $P$ identifies its cokernel with a space of dimension $45-\rho$.
In these bases the first jet induced by $E_1$ is given by the lower right block $J$ of $PE_1Q$, with $45-\rho$ rows and $48-\rho$ columns.
Its entries are rational functions on $Y$ that are defined on $V$.
By hypothesis $J(y_0)$ has rank $45-\rho$, so a minor of $J$ of size $45-\rho$ does not vanish at $y_0$.
The points of $V$ at which this minor does not vanish form a nonempty open subset of $Y$, on which $E_0$ has rank $\rho$ and the first jet has rank $45-\rho$.

Finitely many nonempty open subsets of the irreducible variety $Y$ have a common point.
At such a point \cref{app:PE5:prop2}(iii) applies.
\end{proof}

The hypothesis is again what certificates provide.
The curve $b=a^2+a+1$ is defined over $\F_2$.
So if a sample lies on it, all its conjugates do, and the points produced by \cref{app:PE5:lem3} and by \cref{app:PE5:lem7} lie in $Y$ as soon as the samples do.
For odd $p$ this is no condition.

\subsubsection{Elimination of the mode residue}\label{sec:app:PE5:affine}

The state of a general mode contains the mode residue $H$, which can take $p$ values.
For a small prime one can give a certificate for each value.
The number of certificates then grows with $p$, and for the statement outside a finite set of primes it is necessary to treat $H$ as a variable.
This is possible because $H$ enters the blocks in a very simple way.
The matrix of a general mode is affine in $H$, and the coefficient of $H$ has rank at most one.
Hence the determinant is affine in $H$, and $H$ can be eliminated from two determinants by a determinant of size two.

We recall from \cref{sec:app:PE3} how the index $h$ of the character enters the block of a general mode of the local construction.
Let $r$ be the length of the cycle.
The block has $15$ columns, and its rows belong to five points of the two layers, three rows for each point.
The elimination of the pair rows of the first layer produces a function $P(v,w)$ whose values are row vectors of length $15$.
It has the form
\begin{equation}\label{eq:PE5:Pvw}
P(v,w)=\frac{\pi_{00}+\pi_{10}\,v+\pi_{01}\,w+\pi_{11}\,vw}{v-1},
\end{equation}
where the four row vectors $\pi_{ij}$ have entries that are rational functions of $a$, $b$, $z$ and of $N$, and involve neither $h$ nor $\lambda$.
The block contains this function only through the two sums
\begin{equation}\label{eq:PE5:Pd}
P_d=\sum_{k}z^{-dk}\lambda^{-k}\,P(z^k,\lambda^k),\qquad d=0,1,
\end{equation}
in which $k$ runs over the integers from $1$ to $r-1$ that are not congruent to $\pm1$ or $\pm2$ modulo $r$.
Let $\mathbf P$ be the matrix with the three rows $P_0$, $P_1$, $P_0$.
The three rows of the block that belong to a point with the value $y$ of the new coordinate and with the set $X$ of nonzero old coordinates $x_j$ are
\begin{equation}\label{eq:PE5:noderows}
R-\sum_{j\in X}x_j\lambda^j\Bigl(D_j\operatorname{diag}(L)\,\mathbf P+\frac{J}{d_0}\,P_0\Bigr),
\end{equation}
where $D_j$ is the diagonal matrix with the entries $1,z^j,1$, where $L$ and $J$ are column vectors of length three and $d_0$ is a scalar, and where $R$ is a matrix with three rows and $15$ columns.
The quantities $R$, $L$, $J$, $d_0$ are rational functions of $a$, $b$, $z$, $\lambda$ and $N$, and they contain $h$ only through $\lambda=z^h$.
The sums \eqref{eq:PE5:Pd} are evaluated by the closed formula
\begin{equation}\label{eq:PE5:Sc}
S_c=\sum_{j=1}^{r-1}\frac{z^{cj}}{z^j-1},\qquad S_0=-\frac{r-1}{2},\qquad S_c=S_0+r-c\quad(1\le c\le r-1),
\end{equation}
in which $S_c$ depends only on the residue of $c$ modulo $r$.
This formula is the place where the integers $r$ and $h$ themselves, and not only $z$ and $\lambda$, enter the block.

\begin{lemma}\label{app:PE5:lem9}
Let $p$ be odd.
Consider a general mode of the local construction with the state $(N,H)$, or an interior block of the appended construction with the mode residue $H$.
The matrix $M$ of the block has the form
\[
M=M^{(0)}+H\,c\,\varrho,
\]
where $M^{(0)}$ is a square matrix of size $15$, $c$ is a column vector and $\varrho$ is a row vector, and where the entries of $M^{(0)}$, $c$ and $\varrho$ are rational functions of $a$, $b$, $z$, $\lambda$ that depend on $N$ and do not depend on $H$.
For the local construction $\varrho=\pi_{00}+\pi_{10}$.
\end{lemma}

\begin{proof}
We begin with the local construction, where $r=s$.
Multiply out \eqref{eq:PE5:Pd} with \eqref{eq:PE5:Pvw}.
If the sum is extended to all $k$ from $1$ to $r-1$, the four omitted terms being subtracted afterwards, the coefficient of $\pi_{ij}$ is
\[
\sum_{k=1}^{r-1}\frac{z^{(i-d)k}\,\lambda^{(j-1)k}}{z^k-1}.
\]
For $j=1$ this is $S_{i-d}$.
For $j=0$ we use $\lambda=z^h$ and obtain $S_{i-d-h}$.
Now $1\le h\le r-2$ and $i-d\in\{-1,0,1\}$, so $i-d-h$ lies between $-(r-1)$ and $0$.
If $i-d-h=0$, the sum is $S_0$.
Otherwise $c=i-d-h+r$ lies between $1$ and $r-1$, and \eqref{eq:PE5:Sc} gives $S_c=S_0+r-c=S_0+h+d-i$.
In both cases
\[
S_{i-d-h}=S_0+h+d-i .
\]
In $k$ the integers $r$ and $h$ are replaced by their residues, so that $S_0=-(N-1)/2$, the values $S_{-1}=S_0+1$ and $S_1=S_0+N-1$ depend on $N$ only, and $S_{i-d-h}=S_0+H+d-i$.
Therefore
\[
P_d=H\,(\pi_{00}+\pi_{10})+P_d^{(0)},\qquad d=0,1,
\]
with
\[
P_d^{(0)}=\sum_{i=0}^{1}\pi_{i1}\,S_{i-d}+\sum_{i=0}^{1}\pi_{i0}\,(S_0+d-i)-\sum_{k=\pm1,\pm2}z^{-dk}\lambda^{-k}P(z^k,\lambda^k).
\]
The vectors $P_d^{(0)}$ do not contain $H$.
The coefficient of $H$ is the same row vector $\varrho=\pi_{00}+\pi_{10}$ for $d=0$ and for $d=1$; it is the numerator of \eqref{eq:PE5:Pvw} at $(v,w)=(1,0)$.
So the three rows of the coefficient of $H$ in $\mathbf P$ are equal to $\varrho$, and $\operatorname{diag}(L)\,\mathbf P=H\,L\,\varrho+\operatorname{diag}(L)\,\mathbf P^{(0)}$.
By \eqref{eq:PE5:noderows} the three rows of the block at a point are
\[
R-\sum_{j\in X}x_j\lambda^j\Bigl(D_j\operatorname{diag}(L)\,\mathbf P^{(0)}+\frac{J}{d_0}\,P_0^{(0)}\Bigr)
-H\,\Bigl(\sum_{j\in X}x_j\lambda^j\bigl(D_jL+J/d_0\bigr)\Bigr)\varrho .
\]
The first two terms form the rows of $M^{(0)}$, and the column vector in the last term gives three entries of $c$.
All $15$ rows of a general mode are of this kind.
This proves the assertion for the local construction.

By \cref{sec:app:PE4} the interior block of $\lambda=z^h$ is obtained from the general block of the local construction on the cycle of length $r=s-1$, with $N=-1$, by three operations.
Firstly, corrections that come from the pairs containing the appended coordinate are subtracted; they are rational functions of $a$, $b$, $z$, $\lambda$ and do not involve $H$.
Secondly, multiples of one row are subtracted from four other rows, with factors that do not involve $H$.
Thirdly, this one row is removed and a row that does not involve $H$, coming from the preceding mode, is adjoined.
The first operation changes $M^{(0)}$ only.
The second replaces $c$ by its image under the same row operation, and the third removes one entry of $c$ and adjoins the entry zero.
The row vector $\varrho$ is not changed.
\end{proof}

\begin{lemma}\label{app:PE5:lem10}
Let $M^{(0)}$ be a square matrix over a field, $c$ a column vector and $\varrho$ a row vector of the same size, and let $H$ be a variable.
Then $\det(M^{(0)}+H\,c\,\varrho)$ is a polynomial of degree at most one in $H$.
If $D(H)$ denotes this determinant, then
\[
D(H)=D(0)+H\,\bigl(D(1)-D(0)\bigr).
\]
\end{lemma}

\begin{proof}
The $j$th column of the matrix is $m_j+H\varrho_jc$, where $m_j$ is the $j$th column of $M^{(0)}$.
The determinant is linear in each column.
Its expansion is a sum over the subsets of columns in which the second summand is chosen.
A term with two or more such columns has two columns proportional to $c$ and vanishes.
The remaining terms have degree at most one in $H$.
An affine function of $H$ is determined by its values at $0$ and $1$.
\end{proof}

So for a sample $(a,b)$ the determinant of a general block, as a function of the mode residue, is known from two determinants over $F(z,\lambda)$, those for $H=0$ and for $H=1$.
We write them with a common denominator,
\[
D(0)=\frac{A'}{d},\qquad D(1)-D(0)=\frac{B'}{d},
\]
and put
\begin{equation}\label{eq:PE5:AB}
A=A'\,d\,\pi,\qquad B=B'\,d\,\pi,
\end{equation}
with $\pi$ the product of the pole factor $1+tz$ and of the numerator and the denominator of the pair scalar, which is $q_*$ for the local construction and $q_\times$ for the appended one.
For every value of $H$ the polynomial $A+HB$ is a detector, in the sense of \cref{app:PE5:def3}, of the sample for the state with the mode residue $H$: one takes $P=A'+HB'$ and $D=d$.
The elimination rests on the following elementary fact.

\begin{lemma}\label{app:PE5:lem11}
Let $(A_c,B_c)$, for $c$ in a finite index set, be pairs of polynomials in $z$ and $\lambda$ over $\F_p$.
Let $\mathcal Q$ be the set of the following polynomials: the $A_c$ for those $c$ with $B_c=0$, and the determinants
\[
A_cB_{c'}-A_{c'}B_c
\]
for all pairs of indices.
Suppose that the nonzero elements of $\mathcal Q$ have no common permitted zero.
Then for every permitted point $(z_0,\lambda_0)\in k^2$ and every $H\in k$ there is an index $c$ with $A_c(z_0,\lambda_0)+H\,B_c(z_0,\lambda_0)\ne0$.
The hypothesis and the conclusion are not affected if a pair $(A_c,B_c)$ is divided by a common factor that is a mask, or if an element of $\mathcal Q$ is divided by a mask.
\end{lemma}

\begin{proof}
Suppose that $A_c+HB_c$ vanishes at $(z_0,\lambda_0)$ for all $c$.
Then every vector $(A_c,B_c)$ of values at the point is orthogonal to $(1,H)$.
Any two vectors of the plane that are orthogonal to a fixed nonzero vector are proportional, so all the determinants vanish at the point.
If $B_c$ is the zero polynomial, then $A_c$ vanishes at the point.
So $(z_0,\lambda_0)$ is a common permitted zero of $\mathcal Q$, against the hypothesis.
A mask does not vanish at a permitted point, which gives the last assertion.
\end{proof}

\begin{proposition}\label{app:PE5:prop3}
Let $p$ be odd, and consider the general modes of the local construction with a fixed residue $N$, or the interior blocks of the appended construction.
Let $(a_1,b_1),\dots,(a_m,b_m)$ be samples over a finite field $F$, and let $A_i$, $B_i$ be the polynomials \eqref{eq:PE5:AB} of the $i$th sample.
For $0\le j<\kappa$ let $(A_{ij},B_{ij})$ be the pair formed by the $j$th components of $A_i$ and of $B_i$, divided by the masks that divide both, each as often as possible.
Let $\mathcal Q$ be the set of polynomials formed from all these pairs as in \cref{app:PE5:lem11}, each divided by the masks as often as possible.
If the nonzero elements of $\mathcal Q$ have no common permitted zero, then for every $H\in k$ and every permitted point $(z_0,\lambda_0)\in k^2$ there are an index $i$ and an automorphism $\sigma$ of $F$ such that the block with the mode residue $H$ is defined and invertible at the parameters $(\sigma a_i,\sigma b_i)$ and at the point $(z_0,\lambda_0)$.
\end{proposition}

\begin{proof}
By \cref{app:PE5:lem11} there are $i$ and $j$ with $A_{ij}+HB_{ij}\ne0$ at the point.
The $j$th components of $A_i$ and $B_i$ are $A_{ij}$ and $B_{ij}$ multiplied by a common product of masks, which does not vanish at the point.
So the $j$th component of $A_i$ plus $H$ times the $j$th component of $B_i$ is nonzero at the point.
The proof of \cref{app:PE5:lem2} applies to the expressions $\sigma A_i+H\,\sigma B_i$: their values at the point are the combinations, with the coefficients $(\sigma u)^j$, of the values of the $j$th component of $A_i$ plus $H$ times the $j$th component of $B_i$.
It gives an automorphism $\sigma$ with $(\sigma A_i+H\,\sigma B_i)(z_0,\lambda_0)\ne0$.
As in the proof of \cref{app:PE5:lem3}, the polynomial $\sigma A_i+H\,\sigma B_i$ is a detector of the sample $(\sigma a_i,\sigma b_i)$ for the mode residue $H$, since the formation of the two determinants and of \eqref{eq:PE5:AB} commutes with $\sigma$.
\Cref{app:PE5:lem1} gives the assertion.
\end{proof}

A certificate of this kind is valid for all $H$ in $k$, and in particular for the $p$ residues that occur.
We call it a certificate for all mode residues.
The set $\mathcal Q$ consists of polynomials in $z$ and $\lambda$ over $\F_p$, and the absence of a common permitted zero is proved by the criteria of \cref{app:PE5:lem4}.

\begin{remark}\label{app:PE5:rem1}
Three points about the use of this elimination.
Firstly, it does not suppose that the determinant is a product of a factor in $H$ and a factor in $\lambda$.
Secondly, for the global construction we do not use \cref{app:PE5:lem9}.
The determinants of the general blocks of nine integer samples are computed in \cref{sec:app:PE5:uniform} with $n$ and $h$ as variables, and one reads off from them that the numerator has degree at most one in $h$ and that the denominator does not contain $h$.
\Cref{app:PE5:lem11} is then applied to these numerators.
Thirdly, for the interior blocks, where $N=-1$, the two determinants $D(0)$ and $D(1)$ turn out to be equal for every sample that is used below in a certificate for all mode residues, so that $B=0$, and the determinants of the integer samples in \cref{app:PE5:prop8} do not contain $h$ at all.
The certificate for all mode residues then reduces to a certificate for the single polynomial $A$ of each sample.
This equality is observed for the samples and is not needed in general.
\end{remark}

\subsubsection{Validity outside a finite set of primes}\label{sec:app:PE5:uniform}

The certificates of the second part are computations in one characteristic.
To cover all primes outside a finite set at once, the same computations are carried out over $\Q$, with samples that are pairs of integers and with the residues replaced by variables.
Three things change.
Firstly, the residue $N$ is now a variable $n$, and the certificate has to hold for every value of it.
This is obtained from polynomials in $n$ that have no common root, apart from roots at the residues that are excluded.
Secondly, a resultant with respect to $\lambda$ is now a polynomial in $n$ and $z$.
It is enough to know that for each value of $n$ it is not the zero polynomial in $z$, and this is tested by the substitution $z=2$.
Here $2$ is a value of the variable $z$ in the formal computation; it is not supposed to be a root of unity in any characteristic.
Thirdly, a nonzero polynomial in $z$ excludes only a bounded number of values of $z$, but it may exclude some.
So we no longer prove that every primitive root of unity can be used.
We choose the primitive root, and this is possible when the number of primitive roots exceeds the bound.
This covers all sufficiently large $s$ that are prime to $p$.
For the finitely many remaining $s$ we use that $\mathcal P_{e,3}$ is known in characteristic zero.
The steps at the $s$ divisible by $p$ are treated separately, by a certificate over $\Q$ for the appended construction in which every root is covered.

For integers $a$ and $b$, with $t=b(a+1)-1$, put
\[
v(a,b)=6\,a(a-1)(a-2)\,b(b-1)\,t(t-1)(1+t).
\]
Let $(a,b)$ be a pair of integers with $v(a,b)\ne0$, and consider a mode of the global or of the local construction.
Substituting the integers $a$ and $b$ in the matrix of \cref{app:PE5:prop1}(iv), and selecting columns in a zero mode, we obtain a square matrix $\mathbf M$ over $\Q(n,h,z,\lambda)$.
Write
\[
\det\mathbf M=\frac fg,\qquad q_*=\frac\nu\delta,
\]
with polynomials $f$, $g$ in $n,h,z,\lambda$ and $\nu$, $\delta$ in $n$ that have integer coefficients, and put
\begin{equation}\label{eq:PE5:intdet}
D_{a,b}=f\,g\,(1+tz)\,(1+t-n)\,\nu\,\delta .
\end{equation}
For a special mode $h$ and $\lambda$ do not occur.
This polynomial plays the role of the detector.
The next lemma is the analogue of \cref{app:PE5:lem1} for it.
In this part $k$ denotes an algebraic closure of $\F_p$, where $p$ is the prime under consideration, and a polynomial with integer coefficients is evaluated at elements of $k$ after reduction modulo $p$.

\begin{lemma}\label{app:PE5:lem12}
Let $(a,b)$ be a pair of integers with $v(a,b)\ne0$, let $p$ be a prime that does not divide $v(a,b)$, and let $N\in k$ with $1+t-N\ne0$.
\begin{enumerate}[label=(\roman*)]
\item The pair scalar $q_*$, given by \eqref{eq:PE5:qglobal} for the global and by \eqref{eq:PE5:qlocal} for the local construction, has a value in $k$ at $n=N$.
Suppose that this value is nonzero.
Let $H\in k$ and let $(z_0,\lambda_0)\in k^2$ be a permitted point at which $f\,g\,(1+tz)$, reduced modulo $p$, does not vanish for $n=N$, $h=H$.
Then the residues of $a$ and $b$ modulo $p$ satisfy the scalar conditions \eqref{eq:PE5:scalar} for $N$, and the matrix obtained from $\mathbf M$ by reduction modulo $p$ and the substitution $n=N$, $h=H$ is defined at $(z_0,\lambda_0)$ and invertible there.
If $N$ and $H$ lie in $\F_p$, this matrix is the block of the state $(N,H)$ at the parameters $(a,b)$ modulo $p$.
\item If $D_{a,b}(N,H,z_0,\lambda_0)\ne0$ at a permitted point, then the value of $q_*$ at $n=N$ is nonzero, and (i) applies.
\item The same holds when $n$ is replaced from the beginning by an integer $N_1$ whose residue is $N$.
Then $f$ and $g$ are polynomials in $h,z,\lambda$, and the hypothesis of (i) is that $p$ divides neither $1+t-N_1$ nor the numerator of the rational number $q_*$; the denominator of $q_*$ is then prime to $p$ as well.
\item The same holds for the interior blocks of the appended construction and the matrix of \cref{app:PE5:prop2}(v), with $N=-1$ and with $v(a,b)$ replaced by the integer $v_\times(a,b)=2\,a(a-1)(a-2)\,b(b-1)\,t(t-1)(1+t)(2+t)(t+1-a)$.
No hypothesis on a pair scalar is needed in this case.
\end{enumerate}
\end{lemma}

\begin{proof}
(i) Since $p$ does not divide $v(a,b)$, we have $p>3$, and the integers $a$, $a-1$, $a-2$, $b$, $b-1$, $t$, $t-1$, $1+t$ are units modulo $p$; so is $a+1$, because $1+t=b(a+1)$.
Let $\mathcal A_0$ be the ring generated over the localization $\Z_{(p)}$ by $n$, $h$, $z$, $\lambda$ and by the inverses of $1+t-n$, of the masks and of $1+tz$.
The denominators in the formulas \eqref{eq:PE5:qglobal} and \eqref{eq:PE5:qlocal} are products of $6$, of $a$, $1-a$, $2-a$, $1+a$, $b$, $1-b$, $1+t$ and of $1+t-n$, so $q_*$ lies in $\mathcal A_0$.
Let $\mathcal A$ be the ring obtained from $\mathcal A_0$ by adjoining the inverse of $q_*$.
By \cref{app:PE5:prop1}(iv) the entries of $\mathbf M$ lie in $\mathcal A$.
Hence $\det\mathbf M$ lies in $\mathcal A$, and $g\cdot\det\mathbf M=f$ holds in $\mathcal A$, which is a subring of $\Q(n,h,z,\lambda)$.

Reduction modulo $p$ followed by the substitution $n=N$, $h=H$, $z=z_0$, $\lambda=\lambda_0$ is a ring homomorphism $\phi$ from $\mathcal A_0$ to $k$.
Indeed the elements that are inverted in $\mathcal A_0$ have nonzero images: $1+t-N$ by hypothesis, the masks because the point is permitted, and $1+tz_0$ because it is a factor of a nonzero value.
By hypothesis $\phi(q_*)\ne0$, so $\phi$ extends to $\mathcal A$.
The images of the entries of $\mathbf M$ are the values at $(z_0,\lambda_0)$ of the entries of the reduced matrix, which are therefore defined.
The homomorphism carries the identity $g\cdot\det\mathbf M=f$ to an identity in $k$ in which $f$ and $g$ have nonzero values.
So the determinant of the matrix of values is nonzero.
The product in \eqref{eq:PE5:scalar} is nonzero because $p\nmid v(a,b)$ and $1+t-N\ne0$, and $q_*$ is defined and nonzero.
The identification with the block is the last statement of \cref{app:PE5:prop1}(iv).

(ii) The polynomial $D_{a,b}$ is the product of $f\,g\,(1+tz)$ and of $(1+t-n)\,\nu\,\delta$.
So $1+t-N\ne0$, $\nu(N)\ne0$ and $\delta(N)\ne0$.
The identity $\delta\,q_*=\nu$ holds in $\mathcal A_0$, and $\phi$ carries it to $\delta(N)\,\phi(q_*)=\nu(N)$.
Hence $\phi(q_*)\ne0$.

(iii) The same argument applies to the ring generated over $\Z_{(p)}$ by $h$, $z$, $\lambda$ and the inverses of the masks, of $1+tz$ and of $q_*$, which is now a rational number.
The denominator of $q_*$ divides a product of $6$, of the units listed in (i) and of $1+t-N_1$, so it is prime to $p$.

(iv) By \cref{app:PE5:prop2}(v) the entries lie in the ring generated over $\Z_{(p)}$ by $h$, $z$, $\lambda$ and the inverses of the masks and of $1+tz$, because the scalar factors inverted there divide $v_\times(a,b)$.
The scalar conditions of the appended construction hold because $p\nmid v_\times(a,b)$: the pair scalars of the cycle and of the appended coordinate are products of these factors and their inverses, by \eqref{eq:PE5:qlocal} and \eqref{eq:PE5:qcross} with $N=-1$.
The rest of the proof of (i) applies.
\end{proof}

We begin with the special modes of the global construction.
They have no mode residue, so only $n$ and $z$ occur.

\begin{proposition}\label{app:PE5:prop4}
Consider the zero mode, with its first $13$ columns, and the last mode of the global construction, and the two integer samples $(3,2)$ and $(3,3)$, for which $t=7$ and $t=11$.
For each mode and each sample let $D_{a,b}$ be the polynomial \eqref{eq:PE5:intdet} in $n$ and $z$.
\begin{enumerate}[label=(\roman*)]
\item In the zero mode the polynomials $f$ and $g$ have the degrees $4$ and $3$ in $z$, and in the last mode the degrees $8$ and $7$.
So $D_{a,b}$ has degree at most $8$ in $z$ in the zero mode and at most $16$ in the last mode.
\item The polynomial $D_{a,b}(n,2)$ in $n$ is nonzero.
Let $\sigma_{a,b}$ be the monic polynomial in $\Q[n]$ obtained from it by division by $n$, by $n-1$ and by $n-2$, each as often as possible, and by the leading coefficient.
In the zero mode $\sigma_{3,2}$ and $\sigma_{3,3}$ have degree $25$, in the last mode they have degree $20$, and in each mode their greatest common divisor in $\Q[n]$ is $1$.
\item There is a finite set $\mathcal E_1$ of primes with the following property.
For every prime $p\notin\mathcal E_1$, every $N\in k$ other than $0,1,2$ and each of the two modes, the reduction modulo $p$ of $D_{a,b}(N,z)$ is a nonzero polynomial in $z$ for at least one of the two samples.
\end{enumerate}
\end{proposition}

\begin{proof}
(i) and (ii) are the outcome of exact computations over $\Q$: the two determinants of each sample are computed as rational functions of $n$ and $z$, the pair scalar is computed from \eqref{eq:PE5:qglobal}, the substitution $z=2$ and the divisions are carried out, and the greatest common divisor is found by the Euclidean algorithm in $\Q[n]$.

(iii) Fix a mode.
For each of the two samples write
\[
D_{a,b}(n,2)=m_{a,b}\;n^{e_0}(n-1)^{e_1}(n-2)^{e_2}\;\widetilde\sigma_{a,b}(n),
\]
where $\widetilde\sigma_{a,b}$ is the multiple of $\sigma_{a,b}$ with coprime integer coefficients and $m_{a,b}$ is a nonzero integer.
By (ii) the polynomials $\widetilde\sigma_{3,2}$ and $\widetilde\sigma_{3,3}$ have no common factor over $\Q$, so their resultant with respect to $n$ is a nonzero integer $\varrho$.
Let $\mathcal E_1$ consist of the primes that divide $m_{3,2}\,m_{3,3}\,\varrho$ for one of the two modes.
Let $p\notin\mathcal E_1$.
If the reductions of $\widetilde\sigma_{3,2}$ and $\widetilde\sigma_{3,3}$ had a common zero $N$ in $k$, the argument in the proof of \cref{app:PE5:lem4}(ii) would show that their Sylvester determinant vanishes in $k$, that is, $p\mid\varrho$.
So for every $N\in k$ one of the two, say $\widetilde\sigma_{a,b}$, does not vanish at $N$.
If $N\ne0,1,2$, the displayed factorization gives $D_{a,b}(N,2)\ne0$ in $k$.
Hence $D_{a,b}(N,z)$ is not the zero polynomial.
\end{proof}

For the general modes the mode residue has to be eliminated as well.

\begin{proposition}\label{app:PE5:prop5}
Consider the general modes of the global construction and the nine integer samples
\[
(3,2),\ (3,3),\ (3,4),\ (4,2),\ (4,3),\ (4,4),\ (5,2),\ (5,3),\ (6,2),
\]
numbered from $0$ to $8$ in this order.
Let $f_i/g_i$ be the determinant of the block of the $i$th sample over $\Q(n,h,z,\lambda)$ and let $D_i$ be the polynomial \eqref{eq:PE5:intdet}.
In this proposition the masks are $n$, $n-1$, $n-2$, $z$, $z-1$, $\lambda$, $\lambda-1$, $z\lambda-1$.
\begin{enumerate}[label=(\roman*)]
\item For each of the nine samples $f_i$ has degree one in $h$, and $g_i$ does not contain $h$.
Hence $D_i=A_i+h\,B_i$ with polynomials $A_i$, $B_i$ in $n,z,\lambda$.
\item Divide $A_i$ and $B_i$ by the masks that divide both, each as often as possible, and for $i<j$ let $Q_{ij}$ be the polynomial $A_iB_j-A_jB_i$ divided by the masks as often as possible.
The three polynomials $Q_{01}$, $Q_{23}$, $Q_{45}$ have degree $6$ in $\lambda$, and so have their specializations at $z=2$.
\item For each of these three, let $C_{ij}\in\Q[n]$ be the monic greatest common divisor of the seven coefficients of $Q_{ij}(n,2,\lambda)$ with respect to $\lambda$, and let $Q'_{ij}=Q_{ij}(n,2,\lambda)/C_{ij}$.
For two of the three index pairs put
\[
r_{ij,i'j'}=C_{ij}\,C_{i'j'}\,\operatorname{Res}_\lambda\bigl(Q'_{ij},Q'_{i'j'}\bigr)\in\Q[n].
\]
The polynomials $r_{01,23}$, $r_{01,45}$, $r_{23,45}$ are nonzero.
Let $\varrho_1,\varrho_2,\varrho_3$ be the monic polynomials obtained from them by division by $n$, $n-1$, $n-2$, each as often as possible, and by the leading coefficient.
Their degrees are $155$, $159$ and $195$.
The greatest common divisor of $\varrho_1$ and $\varrho_2$ has degree $27$, and
\[
\gcd(\varrho_1,\varrho_2,\varrho_3)=(n-4)^2 .
\]
The three quotients $\varrho_l/(n-4)^2$ have integer multiples whose reductions modulo $101$ have the degrees $153$, $157$, $193$ and no common factor.
\item There is a finite set $\mathcal E_2$ of primes with the following property.
Let $p\notin\mathcal E_2$ and let $N\in k$ be different from $0,1,2,4$.
Then for two of the three index pairs $01$, $23$, $45$, say $ij$ and $i'j'$, the polynomial
\[
R(z)=\operatorname{Res}_\lambda\bigl(Q_{ij},Q_{i'j'}\bigr)(N,z),
\]
taken modulo $p$, is not the zero polynomial.
Its degree is at most $6\,(\deg_zQ_{ij}+\deg_zQ_{i'j'})$.
If $z_0\in k$ satisfies $R(z_0)\ne0$, then for every $H\in k$ and every $\lambda_0\in k$ such that $(z_0,\lambda_0)$ is permitted, at least one of the four polynomials $D_i$, $D_j$, $D_{i'}$, $D_{j'}$ does not vanish at $(N,H,z_0,\lambda_0)$.
\end{enumerate}
\end{proposition}

\begin{proof}
(i), (ii) and (iii) are again the outcome of exact computations with polynomials over $\Q$.
In (iii) the resultant is that of two polynomials of degree $6$ in $\lambda$ over $\Q[n]$, the determinant of a Sylvester matrix of size $12$.
The last statement of (iii) confirms the greatest common divisor independently: the three quotients have no common factor over $\Q$, because a common factor would give one modulo $101$ when the degrees are preserved.

(iv) The polynomials $A_i$, $B_i$ and $Q_{ij}$ have integer coefficients; the divisions by masks preserve this, since the masks have integer coefficients with greatest common divisor one.
By (iii) there are polynomials $u_1,u_2,u_3\in\Q[n]$ with
\[
u_1\varrho_1+u_2\varrho_2+u_3\varrho_3=(n-4)^2 ,
\]
and there are nonzero rational numbers $\gamma_l$ and exponents such that
\[
r_l=\gamma_l\,n^{e_{0,l}}(n-1)^{e_{1,l}}(n-2)^{e_{2,l}}\,\varrho_l ,
\]
where $r_1,r_2,r_3$ denote the three polynomials of (iii).
Let $\mathcal E_2$ consist of the primes that divide the denominator of a coefficient of one of the polynomials $u_l$, $\varrho_l$, $C_{ij}$, $Q'_{ij}$, or the numerator or the denominator of one of the $\gamma_l$.
This set is finite.
For $p\notin\mathcal E_2$ all these polynomials can be reduced modulo $p$, and the identities between them remain valid.

Let $p\notin\mathcal E_2$ and $N\in k$ with $N\ne0,1,2,4$.
The first identity shows that $\varrho_l(N)\ne0$ for some $l$.
Let $ij$ and $i'j'$ be the two index pairs of this $l$.
The second identity gives $r_l(N)\ne0$, hence $C_{ij}(N)\ne0$, $C_{i'j'}(N)\ne0$ and $\operatorname{Res}_\lambda(Q'_{ij},Q'_{i'j'})(N)\ne0$.
The Sylvester determinant of size $12$ is homogeneous of degree $6$ in the coefficients of each of its two arguments, and it commutes with ring homomorphisms.
Therefore
\[
R(2)=\operatorname{Res}_\lambda\bigl(C_{ij}Q'_{ij},\,C_{i'j'}Q'_{i'j'}\bigr)(N)
=C_{ij}(N)^6\,C_{i'j'}(N)^6\,\operatorname{Res}_\lambda\bigl(Q'_{ij},Q'_{i'j'}\bigr)(N)\ne0 .
\]
Here we used that $Q_{ij}$ and its specialization at $z=2$ have the same degree $6$ in $\lambda$, so that the resultant in (iii), which is formed with the degrees of the specialized polynomials, is the specialization of the Sylvester determinant that defines $R$.
So $R$ is not the zero polynomial.
The bound for its degree is \cref{app:PE5:lem5}(ii).

Let $R(z_0)\ne0$, and suppose that $D_i$, $D_j$, $D_{i'}$, $D_{j'}$ all vanish at $(N,H,z_0,\lambda_0)$ for a permitted point $(z_0,\lambda_0)$.
Each $D_i$ is the product of masks and of $A_i+hB_i$, where $A_i$ and $B_i$ now denote the polynomials after the division in (ii).
The masks do not vanish, because $N\ne0,1,2$ and the point is permitted.
So $A_i+HB_i$ and $A_j+HB_j$ vanish at $(N,z_0,\lambda_0)$, hence so does $A_iB_j-A_jB_i$, and hence $Q_{ij}(N,z_0,\lambda_0)=0$.
In the same way $Q_{i'j'}(N,z_0,\lambda_0)=0$.
By the argument in the proof of \cref{app:PE5:lem4}(ii) the Sylvester determinant vanishes at $z_0$, that is, $R(z_0)=0$.
This is a contradiction.
\end{proof}

The residue $4$ is thus exceptional for the general modes of the global construction, in addition to $0$, $1$ and $2$.
The three residues $1$, $2$, $4$ are treated by the local construction, in which the residue is a fixed number and no variable $n$ is needed.

\begin{proposition}\label{app:PE5:prop6}
Consider the local construction, the four integer samples $(3,2)$, $(3,3)$, $(3,4)$, $(3,5)$, numbered from $0$ to $3$, for which $t=7,11,15,19$, and one of the integers $N_1\in\{1,2,4\}$ in the place of $n$.
\begin{enumerate}[label=(\roman*)]
\item For each sample $v(a,b)\,(1+t-N_1)\ne0$, and the pair scalar \eqref{eq:PE5:qlocal} is a nonzero rational number.
\item Let $f_i/g_i$ be the determinant of the general block of the $i$th sample over $\Q(h,z,\lambda)$.
Then $f_i$ has degree one in $h$ and $g_i$ does not contain $h$, in accordance with \cref{app:PE5:lem9,app:PE5:lem10}.
Put $D_i=f_i\,g_i\,(1+t_iz)=A_i+h\,B_i$, divide $A_i$ and $B_i$ by the masks of the local general modes that divide both, and let $Q_{01}$ and $Q_{23}$ be the polynomials $A_0B_1-A_1B_0$ and $A_2B_3-A_3B_2$ divided by the masks as often as possible.
Both have degree $24$ in $\lambda$, and so have their specializations at $z=2$.
\item The resultant of $Q_{01}(2,\lambda)$ and $Q_{23}(2,\lambda)$ with respect to $\lambda$ is a nonzero integer $\varrho(N_1)$.
It has $12920$ binary digits for $N_1=1$, $11916$ for $N_1=2$ and $11525$ for $N_1=4$.
Moreover the reductions of the two polynomials modulo $w$ have degree $24$ and no common factor, where $w=103$ for $N_1=1$, $w=107$ for $N_1=2$ and $w=101$ for $N_1=4$.
\item For the sample $(3,2)$ the determinant of the zero mode, formed with the first $19$ columns, and the determinant of the last mode are nonzero rational functions of $z$.
In lowest terms the degrees of the numerator and of the denominator are $10$ and $4$ for the zero mode when $N_1$ is $1$ or $2$, they are $8$ and $3$ when $N_1=4$, and they are $19$ and $11$ for the last mode.
\item There is a finite set $\mathcal E_3$ of primes with the following property.
Let $p\notin\mathcal E_3$, let $N_1\in\{1,2,4\}$ and let $N$ be its residue.
Then $R(z)=\operatorname{Res}_\lambda(Q_{01},Q_{23})$, taken modulo $p$, is a nonzero polynomial in $z$ of degree at most $24\,(\deg_zQ_{01}+\deg_zQ_{23})$.
If $R(z_0)\ne0$, then for every $H\in k$ and every $\lambda_0$ such that $(z_0,\lambda_0)$ is permitted, one of $D_0,\dots,D_3$ does not vanish at $(H,z_0,\lambda_0)$.
For the zero mode and for the last mode the polynomial $f\,g\,(1+7z)$ of the sample $(3,2)$ is nonzero modulo $p$; its degree is at most $15$ for the zero mode and at most $31$ for the last mode.
\end{enumerate}
\end{proposition}

\begin{proof}
(i) to (iv) are the outcome of exact computations over $\Q$.
In (iii) the second statement implies that the resultant is nonzero: when the degrees are preserved, the resultant modulo $w$ is the resultant of the reductions, and two polynomials over a field without common factor have a nonzero resultant.

(v) Let $\mathcal E_3$ consist of the primes that divide one of the integers in (i), the numerator or the denominator of one of the pair scalars, one of the three integers $\varrho(N_1)$, or all coefficients of one of the six polynomials $f\,g\,(1+7z)$ of (iv), written with coprime integer $f$ and $g$.
Let $p\notin\mathcal E_3$.
As in the proof of \cref{app:PE5:prop5}, the polynomials $Q_{01}$ and $Q_{23}$ have integer coefficients, and $R(2)$ is the residue of $\varrho(N_1)$, because the specializations at $z=2$ have the full degree $24$.
So $R(2)\ne0$ and $R$ is not zero.
The bound for the degree is \cref{app:PE5:lem5}(ii), and the statement about $D_0,\dots,D_3$ is proved as in \cref{app:PE5:prop5}(iv).
The last statement holds because $p$ does not divide all coefficients, and the degrees are bounded by $10+4+1$, by $8+3+1$ and by $19+11+1$.
\end{proof}

The next lemma compares the number of primitive roots of unity with a bound that does not depend on the order.

\begin{lemma}\label{app:PE5:lem13}
For every integer $s\ge1$ the number $\varphi(s)$ of integers between $1$ and $s$ that are prime to $s$ satisfies $\varphi(s)^2\ge s/2$.
Consequently, if $d\ge0$ is an integer and $s>2d^2$, then $\varphi(s)>d$.
\end{lemma}

\begin{proof}
If $s=\prod_\ell\ell^{e_\ell}$ is the factorization into primes, then
\[
\frac{\varphi(s)^2}{s}=\prod_\ell\ell^{\,e_\ell-2}(\ell-1)^2 .
\]
The factor for $\ell=2$ is $1/2$ if $e_2=1$ and at least $1$ if $e_2\ge2$.
For $\ell\ge3$ the factor is at least $(\ell-1)^2/\ell\ge4/3$.
So the product is at least $1/2$.
If $s>2d^2$, then $\varphi(s)^2\ge s/2>d^2$.
\end{proof}

We combine the three propositions.
Let $d_1$ be the largest of the three degree bounds $6(\deg_zQ_{ij}+\deg_zQ_{i'j'})$ of \cref{app:PE5:prop5}(iv), and let $d_2$ be the largest of the three degree bounds $24(\deg_zQ_{01}+\deg_zQ_{23})$ of \cref{app:PE5:prop6}(v), for $N_1=1,2,4$.
Put
\begin{equation}\label{eq:PE5:Dstar}
D_*=\max\bigl(d_1+8+16,\ d_2+15+31\bigr),\qquad s_0=2D_*^2 .
\end{equation}
These are fixed numbers.
They are determined by the polynomials of the two propositions and depend neither on a prime nor on an embedding dimension.
We have not tried to make them small.

\begin{proposition}\label{app:PE5:prop7}
Let $\mathcal E_{\mathrm{sep}}$ be the union of $\mathcal E_1$, $\mathcal E_2$, $\mathcal E_3$ and of the set of primes that divide $v(a,b)$ for one of the samples $(3,2)$, $(3,3)$, $(3,4)$, $(4,2)$, $(4,3)$, $(4,4)$.
This is a finite set of primes.
For every prime $p\notin\mathcal E_{\mathrm{sep}}$ and every integer $s>s_0$ that is not divisible by $p$, the step at $s$ holds over $k$.
\end{proposition}

\begin{proof}
Let $N$ be the residue of $s$ modulo $p$.
It is not zero.
Since $p$ does not divide $s$, the polynomial $z^s-1$ has $s$ distinct roots in $k$, and exactly $\varphi(s)$ of them are primitive $s$th roots of unity.
By \cref{app:PE5:lem13} and \eqref{eq:PE5:Dstar} we have $\varphi(s)>D_*$.
We have $p>3$, because $6$ divides $v(a,b)$.

Suppose that $N$ is not $1$, $2$ or $4$.
We use the global construction.
\Cref{app:PE5:prop5}(iv) gives a nonzero polynomial $R$ of degree at most $d_1$.
\Cref{app:PE5:prop4}(iii) gives, for the zero mode and for the last mode, a sample among $(3,2)$ and $(3,3)$ whose polynomial $D_{a,b}(N,z)$ is nonzero, of degree at most $8$ and $16$.
These three polynomials have at most $D_*$ roots together.
So there is a primitive $s$th root of unity $z\in k$ that is not a root of any of them.
Let $1\le h\le s-2$ and let $H$ be the residue of $h$.
The point $(z,z^h)$ is permitted by \cref{app:PE5:lem0}, so by \cref{app:PE5:prop5}(iv) one of the polynomials $D_i$ does not vanish at $(N,H,z,z^h)$.
By \cref{app:PE5:lem12}(ii) the block $M_h$ is defined and invertible at the residues of the corresponding integer sample, and these residues satisfy the scalar conditions.
The same lemma applies to the zero mode and to the last mode, for which the point $z$ is permitted.
So the hypothesis of \cref{app:PE5:lem6} is satisfied, and the step at $s$ holds.

Suppose that $N$ is $1$, $2$ or $4$, and let $N_1\in\{1,2,4\}$ be the integer with this residue.
We use the local construction, which is available because $s>s_0\ge5$.
\Cref{app:PE5:prop6}(v) gives three nonzero polynomials in $z$ of degrees at most $d_2$, $15$ and $31$.
We choose a primitive $s$th root of unity $z$ that is not a root of any of them, and we conclude as before, with \cref{app:PE5:lem12}(iii) in the place of \cref{app:PE5:lem12}(ii).
\end{proof}

The embedding dimensions up to $s_0+1$ are covered by characteristic zero.

\begin{lemma}\label{app:PE5:lem14}
For every $e\ge5$ there is a nonzero integer $m_e$ such that $\mathcal P_{e,3}$ holds over $k$ for every prime $p$ that does not divide $m_e$.
\end{lemma}

\begin{proof}
We use the notation of \cref{loc:S08:upper}, with $g=C_e-e-3$ and $l=e+3$.
By \cref{loc:S08:upper} the criterion $\mathcal P_{e,3}$ holds over an algebraically closed field of characteristic zero.
So there are a set of $g$ selected cubics and a configuration of $L_0+g$ points, with coordinates in such a field, at which the evaluation matrix $E_{\mathcal B}$ is invertible and the point-kernel matrix $J$ of \eqref{eq:src:15.2} has rank $gl$.

Regard the $(L_0+g)e$ coordinates of the points as variables.
The determinant $\eta$ of $E_{\mathcal B}$ is a polynomial in them with integer coefficients.
The entries of $E_{\mathcal B}^{-1}$ and of $T=E_{\mathcal B}^{-1}E_{\mathcal O}$ are polynomials with integer coefficients divided by $\eta$.
The coefficients of the relations $F_j$ are entries of $T$, so by \eqref{eq:src:15.2} every entry of $\eta^2J$ is a polynomial with integer coefficients.
Choose a minor of $J$ of size $gl$ that does not vanish at the configuration above.
Its product with $\eta^{2gl}$ is a polynomial $\theta$ with integer coefficients, and $\eta\,\theta$ does not vanish at that configuration.
So $\eta\,\theta$ is not the zero polynomial.
A nonzero polynomial with integer coefficients does not vanish at all points with integer coordinates.
Hence there is a configuration $x^0$ with integer coordinates such that $m_e=\eta(x^0)\,\theta(x^0)$ is a nonzero integer.

Let $p$ be a prime that does not divide $m_e$, and reduce $x^0$ modulo $p$.
The evaluation matrix of the reduced configuration has the determinant $\eta(x^0)$ modulo $p$, which is not zero.
So the reduced points are distinct and their evaluation matrix is invertible.
Since $\eta(x^0)$ is a unit modulo $p$, the matrices $T$ and $J$ of the reduced configuration are the reductions of those of $x^0$.
The chosen minor of $J$ is $\theta(x^0)/\eta(x^0)^{2gl}$ modulo $p$, which is not zero.
So $J$ is onto for the reduced configuration, and $\mathcal P_{e,3}$ holds over $\F_p$ and over $k$.
\end{proof}

The integers $m_e$ are not computed.
The lemma uses only that they exist.

It remains to treat the steps at the embedding dimensions that are divisible by $p$.
Here the appended construction is used with $N=-1$, and a certificate over $\Q$ covers every root of unity and every mode residue.
The certificate is also stated and proved, with the same data, in \cref{app:PE4:prop10,app:PE4:prop11,app:PE4:prop12}; we repeat it here so that this appendix can be read on its own.
We use the integer $v_\times(a,b)$ of \cref{app:PE5:lem12}(iv).

\begin{proposition}\label{app:PE5:prop8}
Consider the appended construction over $\Q$, as in \cref{app:PE5:prop2}(v).
\begin{enumerate}[label=(\roman*)]
\item For each of the four integer samples $(3,b)$, $2\le b\le5$, the determinant of the interior matrix over $\Q(h,z,\lambda)$ is a quotient $f_b/g_b$ of two polynomials in $z$ and $\lambda$ with integer coefficients, which do not contain $h$.
The numerator has degree $7$ in $z$ and $11$ in $\lambda$, and the denominator has degree $3$ in $z$ and $4$ in $\lambda$.
Let $P_b$ be the polynomial with coprime integer coefficients obtained from $f_b\,g_b\,(1+tz)$ by division by the masks of the interior blocks, each as often as possible, and by an integer.
Let $c_b$ be the product of $\abs{v_\times(3,b)}$ and of this integer.
\item Let $R_1$ and $R_2$ be the polynomials in $z$ with coprime integer coefficients obtained from $\operatorname{Res}_\lambda(P_2,P_3)$ and from $\operatorname{Res}_\lambda(P_4,P_5)$ by division by the masks in $z$, each as often as possible, and by integers $c'$ and $c''$.
Both have degree $224$.
Their reductions modulo $103$ have degree $224$ and no common factor.
Hence their resultant with respect to $z$ is a nonzero integer.
Let $C_{\mathrm{int}}$ be the least common multiple of $c_2,c_3,c_4,c_5,c',c''$, and put
\[
B_{\mathrm{int}}=C_{\mathrm{int}}\cdot\abs{\operatorname{Res}_z(R_1,R_2)},\qquad
C_{\mathrm{int}}=15972248685807416559111898143286886400000000 .
\]
\item For each of the nine integer samples $(3,b)$, $2\le b\le9$, and $(4,2)$, numbered from $0$ to $8$ in this order, the elimination of $E_0$ over $\Q(z)$ that is described before \cref{app:PE5:def5} ends after $39$ steps, and the matrix $J$, with $6$ rows and $9$ columns, has rank $6$, by an elimination with six pivots.
Let $Q_i$ be the polynomial in $z$ with coprime integer coefficients obtained from the least common multiple of \cref{app:PE5:def5} by division by the masks, and let $c_i$ be the least common multiple of $\abs{v_\times(a,b)}$ and of all integers that occur as denominators or as common factors of the coefficients of the polynomials entering this least common multiple.
The polynomial $Q_i$ has degree $47$ for eight of the samples and degree $35$ for the sample $(3,5)$.
\item For each of the ten index pairs $(0,j)$ with $1\le j\le8$, $(1,2)$ and $(1,3)$ the polynomials $Q_i$ and $Q_j$ have no common factor.
Let $K_{ij}$ be the product of the least common multiple of $c_i$ and $c_j$ and of $\abs{\operatorname{Res}_z(Q_i,Q_j)}$, and let $B_{\mathrm{exc}}$ be the greatest common divisor of the ten integers $K_{ij}$.
It is a positive integer with $2273$ binary digits.
\item Put $B=2\,B_{\mathrm{int}}\,B_{\mathrm{exc}}$.
For every prime $p$ that does not divide $B$ and every integer $s\ge6$ that is divisible by $p$, the step at $s$ holds over $k$.
\end{enumerate}
\end{proposition}

\begin{proof}
(i) to (iv) are the outcome of exact computations over $\Q$.
The determinant in (i) is computed with $h$ as a variable, and the result does not contain it.
In (ii) the resultant of $R_1$ and $R_2$ is not expanded.
It is nonzero because its residue modulo $103$ is the resultant of the two reductions, which have the full degree $224$ and are coprime.

(v) Let $p$ be a prime that does not divide $B$, let $s\ge6$ be divisible by $p$, put $r=s-1$ and let $z\in k$ be a primitive $r$th root of unity.
Then $p$ is odd and $N=-1$.
We verify the hypotheses of \cref{app:PE5:lem8}, in which $Y$ is the plane.

We claim that for every permitted point $(z_0,\lambda_0)\in k^2$ one of $P_2,\dots,P_5$ does not vanish there.
Suppose that all four vanish.
We have $\operatorname{Res}_\lambda(P_2,P_3)=c'\,\mu\,R_1$ with a product $\mu$ of masks in $z$.
By the argument in the proof of \cref{app:PE5:lem4}(ii) the left side vanishes at $z_0$.
The integer $c'$ divides $C_{\mathrm{int}}$, so it is a unit modulo $p$, and $\mu(z_0)\ne0$.
Hence $R_1(z_0)=0$, and in the same way $R_2(z_0)=0$.
The same argument, applied to $R_1$ and $R_2$ and their Sylvester matrix of size $448$, shows that $p$ divides $\operatorname{Res}_z(R_1,R_2)$.
This contradicts $p\nmid B_{\mathrm{int}}$.

Let $1\le h\le r-2$.
The point $(z,z^h)$ is permitted, so $P_b(z,z^h)\ne0$ for some $b$ between $2$ and $5$.
The polynomial $f_b\,g_b\,(1+tz)$ is the product of $P_b$, of masks and of an integer that divides $c_b$, and $c_b$ divides $C_{\mathrm{int}}$, which is prime to $p$.
So $f_b\,g_b\,(1+tz)$ does not vanish at this point, and $p$ does not divide $v_\times(3,b)$, which divides $c_b$.
By \cref{app:PE5:lem12}(iv), applied with an arbitrary $H$ because $f_b$ and $g_b$ do not contain $h$, the interior block $M_h$ is defined and invertible at the residues of $(3,b)$, and these residues satisfy the scalar conditions of the appended construction.

For the exceptional block, since $p$ does not divide $B_{\mathrm{exc}}$, it does not divide $K_{ij}$ for one of the ten index pairs.
So $c_i$ and $c_j$ are units modulo $p$, and the resultant of $Q_i$ and $Q_j$ is not divisible by $p$.
As before, $Q_i$ and $Q_j$ have no common zero in $k$.
So one of them, say $Q_i$, does not vanish at $z$.
The elimination of (iii) for this sample is a sequence of operations with elements of $\Q(z)$.
Each original denominator and each numerator and denominator of a pivot is an integer multiple of a divisor of $Q_i$ times a product of masks, up to a rational factor whose numerator and denominator divide $c_i$.
So all of them are units in the local ring of the point $z$ over $\Z_{(p)}$, and the elimination can be reduced modulo $p$ and specialized at $z$.
As in the proof of \cref{app:PE5:lem7} it follows that at the residues of the $i$th sample the matrices $E_0$ and $E_1$ are defined at $z$, that $E_0$ has rank $39$ there, and that the first jet has rank $6$.
The scalar conditions hold at these residues because $p$ does not divide $v_\times(a,b)$.

\Cref{app:PE5:lem8} now shows that the step at $s$ holds over $k$.
\end{proof}

The integer $B$ is the fixed nonzero integer of \cref{loc:S08:upper} that detects the excluded primes for the appended construction.
Its factor $B_{\mathrm{int}}$ is defined by an expression that has not been evaluated, and no factorization of $B$ is used.

\begin{theorem}\label{app:PE5:gcd}
Let $\mathcal E$ be the set of primes that lie in $\mathcal E_{\mathrm{sep}}$, or divide the integer $B$ of \cref{app:PE5:prop8}, or divide one of the integers $m_e$ of \cref{app:PE5:lem14} with $5\le e\le s_0+1$.
This is a finite set of primes, and it does not depend on an embedding dimension.
Let $p$ be a prime outside $\mathcal E$ and let $k$ be an algebraically closed field of characteristic $p$.
\begin{enumerate}[label=(\roman*)]
\item The step at $s$ holds over $k$ for every $s>s_0$.
\item The criterion $\mathcal P_{e,3}$ holds over $k$ for every $e\ge5$.
\end{enumerate}
The proof does not determine the set $\mathcal E$.
By \cref{app:PE5:primes} the assertion (ii) also holds for every prime $p\le89$, so that $\mathcal E$ may be replaced by the set of its elements larger than $89$.
\end{theorem}

\begin{proof}
The set $\mathcal E$ is a union of finitely many finite sets.
As explained at the beginning of \cref{sec:app:PE5:method}, we may take for $k$ an algebraic closure of $\F_p$.

(i) Let $s>s_0$.
If $p$ does not divide $s$, the step holds by \cref{app:PE5:prop7}.
If $p$ divides $s$, it holds by \cref{app:PE5:prop8}(v), since $s>s_0\ge6$.

(ii) For $5\le e\le s_0+1$ the prime $p$ does not divide $m_e$, and \cref{app:PE5:lem14} gives $\mathcal P_{e,3}$.
Let $e>s_0+1$ and suppose that $\mathcal P_{e-1,3}$ holds over $k$.
The step at $e-1$ holds by (i), and the transported induction of \cref{sec:app:PE1} gives $\mathcal P_{e,3}$.
By induction $\mathcal P_{e,3}$ holds for all $e\ge5$.
\end{proof}

\begin{remark}\label{app:PE5:rem2}
We explain why the set $\mathcal E$ is not determined.
The proof presents it as the set of prime divisors of finitely many nonzero integers.
Some of these integers are small and explicit, for instance the numbers $v(a,b)$.
Others are specified by a finite expression that has not been evaluated.
This is the case for the resultant of the two polynomials of degree $224$ in \cref{app:PE5:prop8}(ii), for the denominators of the polynomials $u_l$ in the proof of \cref{app:PE5:prop5}(iv), and for the numbers $D_*$ and $s_0$.
The integers $m_e$ of \cref{app:PE5:lem14} are known to exist and nothing more, and they are needed for all $e$ up to $s_0+1$.
So no list of the elements of $\mathcal E$ is available.
The set is sufficient for the proof and is not claimed to be minimal.
The proof does not show that $\mathcal E$ contains no prime larger than $89$, and it does not show the contrary.
\end{remark}

\begin{corollary}\label{app:PE5:cor1}
Let $p$ be a prime outside $\mathcal E$, or a prime $p\le89$, and let $e\ge5$.
Then the assertions of parts (i), (ii) and (iv) of \cref{src:15.5} that concern the row $g=C_e-e-3$ hold in characteristic $p$.
\end{corollary}

\begin{proof}
By \cref{app:PE5:gcd,app:PE5:primes} the criterion $\mathcal P_{e,3}$ holds over an algebraic closure of $\F_p$.
The passage from the criterion to the smoothability of the local algebras of type $(1,e,D_e,C_e-e-3)$, and to the optimal rate of the structural laws with onto quadratic product over algebras over $\F_p$, is described in \cref{loc:S08:upper}.
It uses the criterion over the single prime field $\F_p$ and gives no statement in mixed characteristic.
\end{proof}

The other rows of the two positive intervals do not depend on the characteristic, and the negative interval is part (iii) of \cref{src:15.5}.
So \cref{app:PE5:cor1} completes parts (i) and (ii) of that theorem in positive characteristic.

\begin{remark}\label{app:PE5:rem3}
\raggedright
The computations of this part are stored in the directory \texttt{30\_round85\_sources} of the source package, in the following files.
All of them are computations with polynomials over $\Q$ in exact arithmetic.

The determinants $f_i/g_i$ of the nine integer samples of the global construction, for the general, the zero and the last mode, are in the $27$ files \texttt{continuation\_round70\_fourier\_MODE\_A\_B\_None\_None.json}, as numerators and denominators in the variables $n$, $h$, $z$ and $l$, where $l$ stands for $\lambda$.

For \cref{app:PE5:prop4}, the files \texttt{continuation\_round77\_separable\_uniform\_N\_zero.json} and \texttt{continuation\_round77\_separable\_uniform\_N\_last.json} contain the polynomials $\sigma_{3,2}$ and $\sigma_{3,3}$ and the degrees of the successive greatest common divisors, which are $25$, $0$ and $20$, $0$.

For \cref{app:PE5:prop5}, the file \texttt{continuation\_round78\_uniform\_generic\_specialized\_certificate.json} contains the list of the samples, the three polynomials $\varrho_1,\varrho_2,\varrho_3$ with their index pairs and the degrees $6$, $6$ in $\lambda$, the degrees $155$, $27$, $2$ of the successive greatest common divisors, and the final one, $n^2-8n+16$.

For \cref{app:PE5:prop6}, the determinants are in the files \texttt{continuation\_round77\_separable\_int\_3\_B\_N\_MODE.json}, with $B$ from $2$ to $5$ for the general mode and $B=2$ for the zero and the last mode.
The file \texttt{continuation\_round78\_uniform\_local\_124\_certificate.json} contains, for each of the three residues, the index pairs, the degrees $24$, $24$ in $\lambda$, the modulus $w$ and the number of binary digits of the integer resultant.
The resultants themselves are not stored.

For \cref{app:PE5:prop8}, the determinants of the interior matrix for nine integer samples, the four used above and $(3,6)$, $(3,7)$, $(3,8)$, $(3,9)$, $(4,2)$, are in the files \texttt{continuation\_round76\_integer\_interior\_0\_A\_B.json}; none of them contains $h$.
The file \texttt{continuation\_round76\_integer\_generic\_finite.json} contains the polynomials $P_b$ of seven samples with their integers $c_b$, the polynomials $R_1$ and $R_2$, the integer $C_{\mathrm{int}}$ in hexadecimal notation and the modulus $103$.
The file \texttt{continuation\_round76\_integer\_certificate\_exceptional.json} contains the nine polynomials $Q_i$ with their integers $c_i$, the ten integers $K_{ij}$ and their greatest common divisor $B_{\mathrm{exc}}$.

These computations do not establish more than the propositions state.
In particular they give no information on the residue $4$ for the global construction, on the integers $m_e$, or on the elements of $\mathcal E$.
\end{remark}

\subsubsection{The primes through 89}\label{sec:app:PE5:small}

For a single prime $p$ no uniformity in the prime is needed.
All certificates are then computations over $\F_p$ and over finite extensions of it, and the residue $N$ of the old embedding dimension takes only $p$ values.
For each prime $p\le89$ and each residue $N$ we choose one construction and give certificates for all states of its modes.
The residue $0$ is the inseparable one.
It is treated by the appended construction, with $N=-1$ on its cycle.
For the other residues the choice is as follows.
From $31$ to $89$ the global construction covers all residues except $0$, $1$, $2$, $4$, and the local construction covers $1$, $2$, $4$.
From $5$ to $29$ the global construction covers all residues except $0$, $1$, $2$, and the local construction covers $1$, $2$.
For $p=3$ the global construction is not available, and the local construction covers both nonzero residues.
For $p=2$ the separable steps are those with odd $s$, and they are covered by the reciprocal construction.
\Cref{tab:PE5:primes} summarizes the choices and the certificates.

The induction starts from the starting cases of \cref{sec:app:PE1}, which give $\mathcal P_{e,3}$ over every algebraically closed field for $5\le e\le36$.
We use only the cases $e=5$ and $e=6$.

Two variants of the certificates of \cref{sec:app:PE5:method} occur.
In the first, the samples of the global construction are the integer samples of \cref{sec:app:PE5:uniform}, reduced modulo $p$.
In the second, for $p=5$ and $p=7$, one parameter is kept as a variable.

\begin{lemma}\label{app:PE5:lem15}
Let $p>3$ be a prime, consider a mode of the global construction with a state in which $N\ne0$, and let $a_0\in\F_p$ with $a_0(a_0-1)(a_0-2)(a_0+1)\ne0$.
Let $b$ be a variable, and let $M_{a_0,b}$ be the block of the state with $a=a_0$, a matrix over $\F_p(b,z,\lambda)$; for the zero mode we take the first $13$ columns.
Suppose that the pair scalar $q_*$ of \eqref{eq:PE5:qglobal} with $a=a_0$ is a nonzero element of $\F_p(b)$.
Write the numerator of $\det M_{a_0,b}$, in lowest terms, as $\sum_jb^j\,\Phi_j$ with polynomials $\Phi_j$ in $z$ and $\lambda$.
If $(z_0,\lambda_0)$ is a permitted point at which some $\Phi_j$ does not vanish, then there is $b_0\in k$ such that $(a_0,b_0)$ satisfies the scalar conditions and the block is defined and invertible at $(a_0,b_0)$ and at $(z_0,\lambda_0)$.
\end{lemma}

\begin{proof}
By \cref{app:PE5:prop1}(iv), reduced modulo $p$, the entries of $M_{a_0,b}$ lie in the ring $R_0$ generated over $\F_p$ by $b$, $z$, $\lambda$ and by the inverses of the following elements: the masks; $1+tz$; $b$, $b-1$, $t$, $t-1$, $1+t$, $1+t-N$, with $t=(a_0+1)b-1$; and the numerator and the denominator of $q_*$, which are polynomials in $b$.
Substitute $z_0$ and $\lambda_0$.
Each of these elements becomes a nonzero polynomial in $b$ over $k$.
For the masks this holds because the point is permitted.
The polynomial $1+tz_0=1-z_0+(a_0+1)z_0\,b$ has a nonzero coefficient of $b$, since $z_0\ne0$ and $a_0+1\ne0$.
The polynomials $t$, $t-1$, $1+t$, $1+t-N$ have degree one in $b$, since $a_0+1\ne0$.
The numerator and the denominator of $q_*$ are nonzero by hypothesis.
Let $w(b)$ be the product of all these polynomials.
The substitution is a ring homomorphism $\psi$ from $R_0$ to the ring $k[b][w^{-1}]$.

Let $\det M_{a_0,b}=\Phi/\Gamma$ in lowest terms.
The determinant lies in $R_0$, and $\Gamma\cdot\det M_{a_0,b}=\Phi$ holds in $R_0$.
By hypothesis $\psi(\Phi)=\sum_jb^j\Phi_j(z_0,\lambda_0)$ is a nonzero polynomial.
Hence $\psi(\det M_{a_0,b})$ is a nonzero element of $k[b][w^{-1}]$, of the form $\Psi(b)/w(b)^m$ with a nonzero polynomial $\Psi$.
The field $k$ is infinite, so there is $b_0\in k$ with $w(b_0)\Psi(b_0)\ne0$.
At $(a_0,b_0)$ the scalar conditions hold, the entries of the block are defined at $(z_0,\lambda_0)$, and its determinant there is $\Psi(b_0)/w(b_0)^m\ne0$.
\end{proof}

The hypothesis on $q_*$ is part of the computation of $M_{a_0,b}$, which divides by $q_*$.
We now collect the kinds of certificates in one statement.

\begin{lemma}\label{app:PE5:lem16}
Let $p$ be a prime, and consider a state of a mode of one of the separable constructions, or an interior state of the appended construction.
Let $L$ be a finite list of polynomials over $\F_p$ in $z$ and $\lambda$, or in $z$ alone for a special mode, each of which is of one of the following kinds.
\begin{enumerate}[label=(\alph*)]
\item A stripped component of a detector of a sample over a finite field $F\supseteq\F_p$, in the sense of \cref{app:PE5:def3,app:PE5:def4}.
\item For the global construction and $p>3$: the polynomial $f\,g\,(1+tz)$ of an integer sample $(a,b)$ as in \cref{app:PE5:lem12}, reduced modulo $p$ and evaluated at the residue $N$ and, for a general mode, at the mode residue $H$ of the state, and divided by the masks as often as possible.
Here $p$ does not divide $v(a,b)$, and the residues of $a$ and $b$ satisfy the scalar conditions for $N$.
\item For the global construction and $p>3$: a polynomial $\Phi_j$ of \cref{app:PE5:lem15}, divided by the masks as often as possible.
\end{enumerate}
Suppose that the elements of $L$ have no common permitted zero.
Then for every permitted point there is a pair $(a,b)\in k^2$ that satisfies the scalar conditions of the construction and at which the block of the state is defined and has full row rank at the point.
If $L$ consists of polynomials of kind (a) only and all samples lie on a curve defined over $\F_p$, the pair can be taken on this curve.
\end{lemma}

\begin{proof}
Let $(z_0,\lambda_0)$ be a permitted point.
Some element of $L$ does not vanish there, and since the masks do not vanish either, the polynomial before the division by masks does not vanish.
For kind (a) \cref{app:PE5:lem3} gives a conjugate of a sample, which lies on the curve if the sample does.
For kind (b) \cref{app:PE5:lem12}(i) applies, since the pair scalar of the sample is nonzero at $N$ by the scalar conditions.
For kind (c) \cref{app:PE5:lem15} applies.
\end{proof}

A list $L$ as in the lemma, together with a proof by \cref{app:PE5:lem4} that its elements have no common permitted zero, is a certificate for the state.
For the general modes there is the corresponding certificate for all mode residues.

\begin{lemma}\label{app:PE5:lem17}
Let $p>2$ be a prime and consider the general modes of the local or of the global construction with a fixed nonzero residue $N$, or the interior blocks of the appended construction.
Let $\mathcal L$ be a finite list of pairs $(A,B)$ of polynomials over $\F_p$ in $z$ and $\lambda$, each of one of the following kinds, and each divided by the masks that divide both of its members.
\begin{enumerate}[label=(\alph*)]
\item For the local or the appended construction: the pair of the $j$th components of the polynomials $A_i$ and $B_i$ of \eqref{eq:PE5:AB} of a sample $(a_i,b_i)$ over a finite field.
\item For the global construction and $p>3$: for an integer sample $(a,b)$ as in \cref{app:PE5:lem16}(b), with $f=f_0+h\,f_1$, the reductions modulo $p$ at $n=N$ of $f_0\,g\,(1+tz)$ and of $f_1\,g\,(1+tz)$.
\end{enumerate}
Form the set $\mathcal Q$ from $\mathcal L$ as in \cref{app:PE5:lem11} and divide its elements by the masks as often as possible.
If the nonzero elements of $\mathcal Q$ have no common permitted zero, then for every $H\in k$ and every permitted point there is a pair $(a,b)\in k^2$ that satisfies the scalar conditions and at which the block with the mode residue $H$ is defined and invertible at the point.
\end{lemma}

\begin{proof}
\Cref{app:PE5:lem11} gives a pair $(A,B)$ in $\mathcal L$ with $A+HB\ne0$ at the point.
For kind (a) the proof of \cref{app:PE5:prop3} gives the assertion.
For kind (b) the polynomial $f\,g\,(1+tz)$ does not vanish at $(N,H)$ and the point, and \cref{app:PE5:lem12}(i) gives the assertion.
\end{proof}

The next two propositions turn certificates into steps of the induction.

\begin{proposition}\label{app:PE5:prop9}
Let $p$ be a prime and consider one of the separable constructions under its hypothesis in \cref{tab:PE5:blocks}.
Let $S$ be a set of integers $s$ that are prime to $p$ and at least $3$, at least $5$ for the local construction, and odd for the reciprocal construction.
Suppose that every state that occurs among the modes at some $s\in S$ has a certificate as in \cref{app:PE5:lem16}, or, for the general modes, that the general modes with the residue of $s$ have a certificate for all mode residues as in \cref{app:PE5:lem17}.
Then the step at $s$ holds over $k$ for every $s\in S$.
\end{proposition}

\begin{proof}
Let $s\in S$ and let $z$ be a primitive $s$th root of unity in $k$.
For each mode, of index $h$, the point $(z,z^h)$, or the point $z$ for a special mode, is permitted by \cref{app:PE5:lem0}.
By \cref{app:PE5:lem16} or \cref{app:PE5:lem17} there is a pair $(a_h,b_h)$ that satisfies the scalar conditions and at which $M_h$ is defined and has full row rank.
\Cref{app:PE5:lem6} gives the step at $s$.
\end{proof}

\begin{proposition}\label{app:PE5:prop10}
Let $p$ be a prime and let $Y$ be the plane if $p$ is odd and the curve $b=a^2+a+1$ if $p=2$.
Suppose that the interior states of the appended construction that occur have certificates of kind (a) of \cref{app:PE5:lem16} with samples on $Y$, or that $p$ is odd and they have a certificate for all mode residues as in \cref{app:PE5:lem17}.
Suppose further that the exceptional states that occur have certificates, consisting of samples on $Y$ that have detectors in the sense of \cref{app:PE5:def5} and of a proof by \cref{app:PE5:lem4}(i) or (iv) that the stripped components of the detectors have no common permitted zero.
Then the step at $s$ holds over $k$ for every $s\ge6$ that is divisible by $p$.
\end{proposition}

\begin{proof}
Let $r=s-1$, which is at least $5$, and let $z$ be a primitive $r$th root of unity in $k$.
For $1\le h\le r-2$ the point $(z,z^h)$ is permitted, and \cref{app:PE5:lem16} or \cref{app:PE5:lem17} gives a point of $Y$ at which the interior block $M_h$ is defined and invertible and the scalar conditions hold.
The point $z$ is permitted for the exceptional block.
By the certificate, some stripped component of the detector of some sample does not vanish at $z$.
As in \cref{app:PE5:lem3}, a conjugate of this sample has a detector that does not vanish at $z$, and \cref{app:PE5:lem7} shows that at this conjugate, which lies on $Y$, the matrix $E_0$ has rank $\rho$ and the first jet has rank $45-\rho$.
\Cref{app:PE5:lem8} gives the step at $s$.
\end{proof}

We now list the certificates.
They are exact computations, carried out with the methods of \cref{sec:app:PE5:method,sec:app:PE5:affine}, and the propositions below state their outcome.
An element of a field $F=\F_p[u]/(\chi(u))$ of degree $\kappa$ is given by an integer $m$ between $0$ and $p^\kappa-1$: if $m=\sum_jd_jp^j$ with digits $0\le d_j<p$, then $m$ stands for $\sum_jd_ju^j$.
Thus for $p=2$ and $\chi=u^4+u+1$ the pair $(9,5)$ is the sample $(1+u^3,1+u^2)$.

\begin{proposition}\label{app:PE5:prop11}
Let $p=2$ and $F=\F_2[u]/(u^4+u+1)$, and consider the single sample $(a,b)=(9,5)$.
It satisfies $b=a^2+a+1$.
\begin{enumerate}[label=(\roman*)]
\item Reciprocal construction.
There are $14$ states: eight general states, given by the residues of $s$ and of $h$ modulo $4$ with $s$ odd, and two states for each of the zero, the first and the last mode, given by the residue of $s$ modulo $4$.
For each state the detector of the sample, with the factor $\pi=\operatorname{num}(q_*)\operatorname{den}(q_*)(1+tz)(z+t)$, is computed over $F(z,\lambda)$ or $F(z)$; in the zero mode a set of $11$ columns is selected.
Its four components, stripped of the masks, have no common permitted zero: for the general states by resultants with respect to $\lambda$ and a greatest common divisor in $z$, for the special states by a greatest common divisor in $z$.
\item Appended construction.
There are four interior states, given by the residue of $r$ modulo $4$, which is $1$ or $3$, and the residue of $h$ modulo $2$, and two exceptional states, given by the residue of $r$ modulo $4$.
For each interior state the stripped components of the detector of the sample have no common permitted zero, by resultants and a greatest common divisor.
For each exceptional state the elimination of $E_0$ over $F(z)$ has $43$ pivots, the matrix $J$ has two rows and five columns and a nonzero minor of size two, and the stripped components of the detector of \cref{app:PE5:def5} have a constant greatest common divisor.
\end{enumerate}
Consequently the step at $s$ holds over $k$ for every odd $s\ge3$ and for every even $s\ge6$.
\end{proposition}

\begin{proof}
The statements (i) and (ii) are the outcome of the computations.
The identity $b=a^2+a+1$ is checked in $F$: since $u^4=u+1$, we have $a^2=1+u^6=1+u^2+u^3$, so that $a^2+a+1=1+u^2=b$.
The step at odd $s$ follows from (i) and \cref{app:PE5:prop9}.
The step at even $s\ge6$ follows from (ii) and \cref{app:PE5:prop10}, with $\rho=43$.
\end{proof}

\begin{proposition}\label{app:PE5:prop12}
Let $p=3$ and $F=\F_3[u]/(u^3+2u+1)$.
\begin{enumerate}[label=(\roman*)]
\item Local construction, residues $N=1,2$.
There are $10$ states: for each $N$ the three general states with $H\in\F_3$, the zero mode and the last mode.
Each has a certificate of kind (a), with the samples $(15,18)$ and $(6,11)$ for the general states with $N=1$, and with the sample $(15,18)$ for the other states.
In the zero mode $19$ of the $22$ columns are selected.
\item Appended construction, $N=2$.
The three interior states with $H\in\F_3$ and the exceptional state have certificates with the single sample $(15,18)$.
For the exceptional state the elimination of $E_0$ over $F(z)$ has $39$ pivots, and $J$, with six rows and nine columns, has rank six.
\end{enumerate}
Consequently the step at $s$ holds over $k$ for every $s\ge5$ that is prime to $3$ and for every $s\ge6$ that is divisible by $3$.
\end{proposition}

\begin{proof}
The statements (i) and (ii) are the outcome of the computations, and \cref{app:PE5:prop9,app:PE5:prop10} give the steps.
\end{proof}

\begin{proposition}\label{app:PE5:prop13}
Let $p\in\{5,7\}$, and let $F=\F_5[u]/(u^2+2)$ if $p=5$ and $F=\F_7[u]/(u^2+1)$ if $p=7$.
\begin{enumerate}[label=(\roman*)]
\item Global construction, residues $N=3,\dots,p-1$.
Every state, that is, every general state $(N,H)$ with $H\in\F_p$ and every zero or last state, has a certificate as in \cref{app:PE5:lem16}.
Its list $L$ consists of polynomials of kind (b) from those of the nine integer samples of \cref{app:PE5:prop5} that satisfy the scalar conditions modulo $p$, and of further polynomials.
For $p=5$ all $14$ states use in addition the polynomials $\Phi_j$ of \cref{app:PE5:lem15} with $a_0=3$.
For $p=7$, $18$ of the $36$ states use further samples in $\F_7$, among $(3,5)$, $(3,6)$, $(4,5)$, $(5,4)$, and $10$ of them use in addition the polynomials $\Phi_j$ with $a_0=3$.
\item Local construction, residues $N=1,2$.
Each of the $2(p+2)$ states has a certificate of kind (a) over $F$, with samples among $(13,23)$, $(21,12)$, $(15,22)$ for $p=5$ and among $(9,26)$, $(42,13)$, $(31,3)$ for $p=7$.
\item Appended construction, $N=p-1$.
Each of the $p$ interior states with $H\in\F_p$ has a certificate of kind (a) over $F$, with the samples $(10,3)$, $(16,9)$, $(8,8)$, $(17,12)$ for $p=5$ and $(45,9)$, $(32,29)$, $(19,43)$ for $p=7$.
The exceptional state has a certificate with the samples $(10,3)$, $(16,9)$ for $p=5$ and $(45,9)$, $(32,29)$, $(19,43)$ for $p=7$; for each of them the elimination of $E_0$ has $39$ pivots and $J$ has rank six.
\end{enumerate}
Consequently the step at $s$ holds over $k$ for every $s\ge6$.
\end{proposition}

\begin{proof}
The statements (i), (ii) and (iii) are the outcome of the computations.
The hypothesis of \cref{app:PE5:lem15} with $a_0=3$ holds, since $a_0(a_0-1)(a_0-2)(a_0+1)=24$ is prime to $5$ and to $7$, and the computation of the block divides by $q_*$.
Let $s\ge6$.
If $s$ is prime to $p$ and its residue is at least $3$, \cref{app:PE5:prop9} applies with the global construction; if the residue is $1$ or $2$, it applies with the local construction.
If $p$ divides $s$, \cref{app:PE5:prop10} applies.
\end{proof}

\begin{proposition}\label{app:PE5:prop14}
Let $p\in\{11,13\}$, and let $F=\F_{11}[u]/(u^2+1)$ if $p=11$ and $F=\F_{13}[u]/(u^2+2)$ if $p=13$.
\begin{enumerate}[label=(\roman*)]
\item Global construction, residues $N=3,\dots,p-1$.
Every state has a certificate as in \cref{app:PE5:lem16}, with polynomials of kind (b) from the nine integer samples and, for $9$ states when $p=11$ and $4$ states when $p=13$, with further samples in $\F_p$ among $(3,5)$, $(3,7)$, $(3,8)$, respectively $(3,5)$, $(3,6)$.
There are $104$ states for $p=11$ and $150$ states for $p=13$.
For $p=11$ one state is settled by \cref{app:PE5:lem4}(iii) and the others by \cref{app:PE5:lem4}(ii) or (iv).
\item Local construction, residues $N=1,2$.
Each of the $2(p+2)$ states has a certificate of kind (a) over $F$, with samples among $(24,118)$, $(71,52)$, $(7,13)$ for $p=11$ and among $(157,139)$, $(155,81)$ for $p=13$.
\item Appended construction, $N=p-1$.
Each of the $p$ interior states has a certificate of kind (a) over $F$, with the samples $(97,18)$, $(40,107)$ for $p=11$ and $(39,9)$, $(135,125)$ for $p=13$.
The exceptional state has a certificate with the samples $(97,18)$, $(40,107)$, $(109,53)$ for $p=11$ and $(39,9)$, $(135,125)$ for $p=13$, each with $39$ pivots for $E_0$ and a jet of rank six.
\end{enumerate}
Consequently the step at $s$ holds over $k$ for every $s\ge6$.
\end{proposition}

\begin{proof}
As for \cref{app:PE5:prop13}.
\end{proof}

\begin{proposition}\label{app:PE5:prop15}
Let $p\in\{17,19,23,29\}$, and let $F=\F_p[u]/(u^2+c)$, where $c$ is the least positive integer for which $-c$ is not a square modulo $p$; thus $c=3,1,1,2$.
\begin{enumerate}[label=(\roman*)]
\item Global construction, residues $N=3,\dots,p-1$.
Every state has a certificate as in \cref{app:PE5:lem16}, with polynomials of kind (b) from the nine integer samples.
For $p=17$, $17$ states use in addition samples in $\F_{17}$ among $(3,5)$, $(3,6)$, $(3,7)$, and for $p=19$, $3$ states use in addition the sample $(3,6)$.
For $p=23$ and $p=29$ the nine integer samples suffice.
The numbers of states are $266$, $336$, $500$ and $806$.
\item Local construction, residues $N=1,2$.
The general modes have a certificate for all mode residues of kind (a) of \cref{app:PE5:lem17}, with two or three samples over $F$.
The zero and the last mode have certificates of kind (a), with one or two samples.
\item Appended construction, $N=p-1$.
The interior blocks have a certificate for all mode residues of kind (a), with two samples over $F$; for each of these samples the polynomial $B$ of \eqref{eq:PE5:AB} is zero.
The exceptional state has a certificate with one or two samples, each with $39$ pivots for $E_0$ and a jet of rank six.
\end{enumerate}
Consequently the step at $s$ holds over $k$ for every $s\ge6$.
\end{proposition}

\begin{proof}
As for \cref{app:PE5:prop13}.
\end{proof}

\begin{proposition}\label{app:PE5:prop16}
Let $p$ be one of the fourteen primes $31,37,41,43,47,53,59,61,67,71,73,79,83,89$, and let $F=\F_p[u]/(u^2+c)$ with $c$ the least positive integer for which $-c$ is not a square modulo $p$.
Thus $c=1$ for $p=31,43,47,59,67,71,79,83$, $c=2$ for $p=37,53,61$, $c=3$ for $p=41,89$ and $c=5$ for $p=73$.
\begin{enumerate}[label=(\roman*)]
\item Global construction, the $p-4$ residues $N$ with $3\le N\le p-1$ and $N\ne4$.
For each such $N$ the zero mode and the last mode have certificates of kind (b) of \cref{app:PE5:lem16}, from the nine integer samples, settled by a greatest common divisor in $z$.
The general modes have a certificate for all mode residues of kind (b) of \cref{app:PE5:lem17}, from the nine integer samples.
In it the resultants with respect to $\lambda$ of pairs of elements of $\mathcal Q$, or the greatest common divisors of pairs of elements without $\lambda$, are formed one after the other, and the greatest common divisor in $z$ of those formed so far, divided by $z$ and $z-1$ as often as possible, becomes constant after between $4$ and $13$ of them.
\item Local construction, residues $N=1,2,4$.
The general modes have a certificate for all mode residues of kind (a) of \cref{app:PE5:lem17}, with two or three samples over $F$.
The zero and the last mode have certificates of kind (a), with one or two samples.
\item Appended construction, $N=p-1$.
As in \cref{app:PE5:prop15}(iii).
\end{enumerate}
Consequently the step at $s$ holds over $k$ for every $s\ge6$.
\end{proposition}

\begin{proof}
The statements (i), (ii) and (iii) are the outcome of the computations.
Let $s\ge6$.
If the residue of $s$ is not $0$, $1$, $2$ or $4$, \cref{app:PE5:prop9} applies with the global construction; if it is $1$, $2$ or $4$, it applies with the local construction, since $s\ge5$.
If $p$ divides $s$, \cref{app:PE5:prop10} applies.
\end{proof}

\begin{table}[ht]
\centering
\small
\begin{tabular}{@{}rllll@{}}
\toprule
$p$ & $\chi(u)$ & global construction & local construction & appended construction\\
\midrule
$2$ & $u^4+u+1$ & reciprocal, odd $s$: $14$ states & --- & $4$ interior, $2$ exceptional states\\
$3$ & $u^3+2u+1$ & --- & $N=1,2$: $10$ states & $H\in\F_3$; exceptional\\
$5$ & $u^2+2$ & $N=3,4$: $14$ states, variable $b$ & $N=1,2$: $14$ states & $H\in\F_5$; exceptional\\
$7$ & $u^2+1$ & $N=3,\dots,6$: $36$ states, variable $b$ & $N=1,2$: $18$ states & $H\in\F_7$; exceptional\\
$11$ & $u^2+1$ & $N=3,\dots,10$: $104$ states & $N=1,2$: $26$ states & $H\in\F_{11}$; exceptional\\
$13$ & $u^2+2$ & $N=3,\dots,12$: $150$ states & $N=1,2$: $30$ states & $H\in\F_{13}$; exceptional\\
$17$ & $u^2+3$ & $N=3,\dots,16$: $266$ states & $N=1,2$: all $H$ & all $H$; exceptional\\
$19$ & $u^2+1$ & $N=3,\dots,18$: $336$ states & $N=1,2$: all $H$ & all $H$; exceptional\\
$23$ & $u^2+1$ & $N=3,\dots,22$: $500$ states & $N=1,2$: all $H$ & all $H$; exceptional\\
$29$ & $u^2+2$ & $N=3,\dots,28$: $806$ states & $N=1,2$: all $H$ & all $H$; exceptional\\
$31$ & $u^2+1$ & $N\ne0,1,2,4$: all $H$ & $N=1,2,4$: all $H$ & all $H$; exceptional\\
$37$ & $u^2+2$ & $N\ne0,1,2,4$: all $H$ & $N=1,2,4$: all $H$ & all $H$; exceptional\\
$41$ & $u^2+3$ & $N\ne0,1,2,4$: all $H$ & $N=1,2,4$: all $H$ & all $H$; exceptional\\
$43$ & $u^2+1$ & $N\ne0,1,2,4$: all $H$ & $N=1,2,4$: all $H$ & all $H$; exceptional\\
$47$ & $u^2+1$ & $N\ne0,1,2,4$: all $H$ & $N=1,2,4$: all $H$ & all $H$; exceptional\\
$53$ & $u^2+2$ & $N\ne0,1,2,4$: all $H$ & $N=1,2,4$: all $H$ & all $H$; exceptional\\
$59$ & $u^2+1$ & $N\ne0,1,2,4$: all $H$ & $N=1,2,4$: all $H$ & all $H$; exceptional\\
$61$ & $u^2+2$ & $N\ne0,1,2,4$: all $H$ & $N=1,2,4$: all $H$ & all $H$; exceptional\\
$67$ & $u^2+1$ & $N\ne0,1,2,4$: all $H$ & $N=1,2,4$: all $H$ & all $H$; exceptional\\
$71$ & $u^2+1$ & $N\ne0,1,2,4$: all $H$ & $N=1,2,4$: all $H$ & all $H$; exceptional\\
$73$ & $u^2+5$ & $N\ne0,1,2,4$: all $H$ & $N=1,2,4$: all $H$ & all $H$; exceptional\\
$79$ & $u^2+1$ & $N\ne0,1,2,4$: all $H$ & $N=1,2,4$: all $H$ & all $H$; exceptional\\
$83$ & $u^2+1$ & $N\ne0,1,2,4$: all $H$ & $N=1,2,4$: all $H$ & all $H$; exceptional\\
$89$ & $u^2+3$ & $N\ne0,1,2,4$: all $H$ & $N=1,2,4$: all $H$ & all $H$; exceptional\\
\bottomrule
\end{tabular}
\caption{The certificates for the primes through $89$.
The residue $N$ is that of the old embedding dimension $s$ modulo $p$; the residue $0$ is covered by the appended construction, whose cycle has the residue $N=-1$.
The field $F=\F_p[u]/(\chi(u))$ contains the samples of the local and of the appended construction, and for $p=2$ also those of the reciprocal construction.
The samples of the global construction are integer pairs reduced modulo $p$ or pairs in $\F_p$, and for $p=5,7$ some states use the variable $b$ of \cref{app:PE5:lem15}.
A number of states means a certificate for each state, as in \cref{app:PE5:lem16}; the entry all $H$ means a certificate for all mode residues of the general modes or of the interior blocks, as in \cref{app:PE5:lem17}, together with certificates for the special modes.
For $p=2$ the states are given by residues modulo $4$, as in \cref{app:PE5:prop11}.}
\label{tab:PE5:primes}
\end{table}

\begin{theorem}\label{app:PE5:primes}
Let $p\le89$ be a prime and let $k$ be an algebraically closed field of characteristic $p$.
\begin{enumerate}[label=(\roman*)]
\item For every $s\ge6$ the step at $s$ holds over $k$.
The construction and the certificates that are used for each residue of $s$ modulo $p$ are listed in \cref{tab:PE5:primes}.
\item The criterion $\mathcal P_{e,3}$ holds over $k$ for every $e\ge5$.
\item For every $e\ge5$ the radical Hilbert types $(1,e,D_e,g)$, $1\le g\le C_e$, of local algebras over $k$ are universally geometrically smoothable exactly in the two intervals \eqref{eq:src:15.1}.
The structural laws of part (iv) of \cref{src:15.5} in these intervals have optimal multiplication rate over every nonzero commutative $\F_p$-algebra.
\end{enumerate}
\end{theorem}

\begin{proof}
As explained at the beginning of \cref{sec:app:PE5:method}, we may take for $k$ an algebraic closure of $\F_p$.

(i) For $p=2$ and $p=3$ this is \cref{app:PE5:prop11,app:PE5:prop12}; for $p=2$ every $s\ge6$ is odd or even, and for $p=3$ every $s\ge6$ is either prime to $3$ or divisible by $3$.
For the other primes it is \cref{app:PE5:prop13,app:PE5:prop14,app:PE5:prop15,app:PE5:prop16}.

(ii) By the starting cases of \cref{sec:app:PE1}, $\mathcal P_{5,3}$ and $\mathcal P_{6,3}$ hold over $k$.
If $e\ge6$ and $\mathcal P_{e,3}$ holds, then the step at $e$ holds by (i), and the transported induction of \cref{sec:app:PE1} gives $\mathcal P_{e+1,3}$.

(iii) By (ii) and \cref{app:PE5:cor1}, the assertions of \cref{src:15.5} that concern the row $g=C_e-e-3$ hold in characteristic $p$.
The rows $1\le g\le3$ and $C_e-e-2\le g\le C_e$ do not depend on the characteristic, as described in \cref{loc:S08:upper}, and part (iii) of \cref{src:15.5} gives the nonsmoothable generic algebra for $4\le g\le C_e-e-4$ in every characteristic.
\end{proof}

This proves part (ii) of \cref{src:15.5}.
The certificates of each prime are uniform in the embedding dimension: each covers all $s$ in a residue class at once, and no computation depends on $s$.

\begin{remark}\label{app:PE5:rem4}
For primes larger than $89$ the only statement is \cref{app:PE5:gcd}, which excludes an undetermined finite set of primes.
The certificates of this part have not been completed for the characteristics $97$ and $101$, and we make no claim for them beyond \cref{app:PE5:gcd}.
\end{remark}

\begin{remark}\label{app:PE5:rem5}
\raggedright
We list the files of the source package that contain the certificates of this part.
The directory is \texttt{30\_round85\_sources} unless another one is named.
Each file contains the prime, the field polynomial $\chi$ by its coefficients, the state, the samples in the encoding described before \cref{app:PE5:prop11}, and a flag that says whether the certificate was completed; in all files used here the flag says that it was.

For $p=2$, the reciprocal construction: \texttt{continuation\_round72\_extension\_2\_MODE.json} with MODE one of \texttt{zero}, \texttt{first}, \texttt{last}, \texttt{generic}.
The appended construction: \texttt{continuation\_round74\_fixed\_cert\_interior\_R\_H.json} with R in $\{1,3\}$ and H in $\{0,1\}$, and \texttt{continuation\_round74\_fixed\_cert\_exceptional\_R\_0.json} with R in $\{1,3\}$.

For $p=3,5,7$, the local construction: \texttt{continuation\_round73\_local\_final\_P\_MODE\_N\_H\_0.json} in the directory \texttt{30\_round73\_sources}.
For $p=11,13$, the local construction: \texttt{continuation\_round73\_local\_r76\_P\_MODE\_N\_H\_0.json}.

For $p=3$, the appended construction: \texttt{continuation\_round75\_odd\_cert\_3\_interior\_H\_15\_18.json} with H in $\{0,1,2\}$ and \texttt{continuation\_round75\_odd\_cert\_3\_exceptional\_0\_15\_18.json}.
For $p=5,7,11,13$: \texttt{continuation\_round76\_curve\_cert\_P\_interior\_H\_1.json} for all H, and \texttt{continuation\_round76\_curve\_cert\_P\_exceptional\_0\_1.json}.

For the global construction with $5\le p\le23$: \texttt{continuation\_round71\_modular\_P.json}, in the directory \texttt{29\_round72\_sources} for $p=5,7$.
These files list the states that needed samples beyond the nine integer samples, with these samples; the word symbolic marks the use of \cref{app:PE5:lem15}.
For $p=29$: \texttt{continuation\_round71\_residues\_29.json}.
The nine integer samples are the files \texttt{continuation\_round70\_fourier\_MODE\_A\_B\_None\_None.json} of \cref{app:PE5:rem3}.

For $17\le p\le89$, the local and the appended construction: \texttt{continuation\_round77\_prime\_P\_N\_MODE.json}, with MODE in \texttt{generic}, \texttt{zero}, \texttt{last} for $N=1,2$ and, when $p\ge31$, $N=4$, and with MODE in \texttt{appinterior}, \texttt{appexceptional} for $N=p-1$.
A sample marked \texttt{affineH} has a nonzero polynomial $B$ in \eqref{eq:PE5:AB}, and one marked \texttt{allH} has $B=0$.
For example, the file \texttt{continuation\_round77\_prime\_83\_2\_generic.json}, which first appears in the directory \texttt{30\_round84\_sources}, certifies the general modes of the local construction for $p=83$ and $N=2$, over $\F_{83}[u]/(u^2+1)$, with the two samples $(3763,2835)$ and $(5536,2451)$, that is, $(28+45u,\,13+34u)$ and $(58+66u,\,44+29u)$.

For $31\le p\le89$, the global construction: \texttt{continuation\_round79\_global\_affine\_P.json}.
For each residue it states that the special modes and the general modes are certified, and it lists the sequence of pairs of elements of $\mathcal Q$ whose resultants lower the degree of the greatest common divisor, with these degrees; its list of residues that are not certified is empty.
\end{remark}

\begin{remark}\label{app:PE5:rem6}
We state what these computations establish and what they do not.
Each certificate is an exact computation over a finite field.
The determinants and the resultants are obtained by interpolation on full grids as in \cref{app:PE5:lem5}, or by fraction-free elimination; no value of $z$ or of $\lambda$ is sampled, and no identity is inferred from fewer points than the degree bounds require.
A certificate says nothing about the parameters at which the step holds beyond their existence, and it does not bound the number of exceptional parameters.

Several certificates were recomputed by a second, independent program.
For the global construction with $31\le p\le89$ this program expands each resultant listed in the file as the determinant of the Sylvester matrix over $\F_p[z]$, without grid evaluation, and checks the degrees of the successive greatest common divisors.
It was run on at least $30$ of the residue states of the primes $37$, $41$, $43$; for the other states the certificates rest on the first computation alone.
For the global construction with $p=11$ the per-state certificates were recomputed in full by an independent program, using resultants over $\F_{11}[z]$ and a saturation with another monomial order.
For the reciprocal construction with $p=2$ the certificates were recomputed in full, with an independent multiplication in the field $F$.
These second computations are confirmations and are not needed for the proofs.
\end{remark}

\section{Advice at small degrees and blocks of fixed size: complete proofs}\label{sec:app:PF}

This appendix proves two groups of statements of \cref{sec:src:10} whose proofs were not given there.

The first is the form of the advice theorem on which the proof of \cref{src:10.1:thm1} relies when the degree is small.
In that form the advice depends on the degree $d$ and on the scope bound $h$, and its length is exponential in $d$.
It is \cref{app:PF:advice}, and it is proved in \cref{sec:app:PF:advice}.

The second is the row of \cref{tab:S15a:regimes} on arbitrary blocks of fixed size.
That row stands for several theorems, which are stated and proved in \cref{app:PF:fixed-size}.
Three of them are uniform zero tests with a fixed saving when a fixed fraction of the groups lies in small blocks, and one is an explicit hitting family for such inputs.
The last is the prefix method of the table, which propagates a basis of prefix states with fast matrix multiplication and covers block sizes up to seven.
The theorem for eligible blocks to which \cref{sec:src:10.6} compares its main result is among them; it is \cref{app:PF:eligible}.

We use the notation of \cref{sec:src:10}.
A prime $p$ is fixed.
The input is a sum
\[
F=\sum_{a=1}^{N}\ \prod_{B\in\pi_a}f_{a,B}
\]
of $N\ge1$ partition products on $d$ groups of alphabet $m\ge2$, with explicit factor tables over $\F_p$, and the partitions $\pi_a$ may all be different.
We write $K\le N$ for the number of distinct partitions among $\pi_1,\dots,\pi_N$, and we call a block of one of these partitions an input block.
Zero tests with witness, rank-one probes, contractions and hitting families are as defined at the beginning of \cref{sec:src:10}.

\subsection{Advice that depends on the degree}
\label{sec:app:PF:advice}

The proof of \cref{src:10.1:thm1} for large degrees cuts the groups into chunks of $s=O(\log N)$ groups and contracts one chunk at a time.
When $d<C'\log_2(N+2)$ no such chunk fits into the $d$ groups.
In this subsection a stage of the algorithm contracts one digit of every group, so that a stage involves all $d$ groups at once.
The family of probes for such a stage must hit sums of $N$ partition products on $d$ groups whose scopes have up to $h$ groups.
By the counting argument of \cref{src:10.1:lem2} there is such a family with about $q^h$ probes when the digit has alphabet $q$, up to a factor $A$ that is polynomial in $N$ and $d$.
Over $r$ stages the factors $A$ multiply to $A^r$.
This is harmless only if the stages are few, which means that the digits must be large: we need $q$ of the order of $A^{8/(\eta d)}$.
A family for such a digit has about $q^h\le2^dA^{8/\eta}$ probes.
This is the reason why the advice of this subsection has a length that is exponential in the degree.
It is short enough for the use that \cref{sec:src:10.1} makes of it, because there $d=O(\log N)$.

Fix a rational constant $0<\eta<1$, and let $h\le(1-\eta)d$ bound the sizes of all input blocks, as in \cref{sec:src:10.1}.
No restriction is imposed on the number $K$ of distinct partitions.

\begin{theorem}\label{app:PF:advice}
Fix a prime $p$ and a rational constant $0<\eta<1$.
For all integers $d\ge1$, $N\ge1$ and $h$ with $1\le h\le(1-\eta)d$ there is an advice string with the following properties.
\begin{enumerate}[label=(\roman*)]
\item The advice depends only on $p$, $\eta$, $d$, $h$ and $N$.
It does not depend on the alphabet $m$ or on the supplied partitions.
Its length is
\[
2^{O_\eta(d)}\,(N+d+2)^{O_{p,\eta}(1)}
\]
bits.
\item For all sufficiently large $d$, a deterministic algorithm that is given the advice decides whether $F=0$ for every input $F$ with these values of $d$, $h$ and $N$ and with any alphabet $m\ge2$, and on rejection it returns a nonzero coefficient of the original input.
Its time is
\[
\poly_{p,\eta}(N,d,\log(2m))\,m^{(1-\eta/2)d}.
\]
\item The advice is a list of hitting families of rank-one probes, and it encodes no answer for any particular input.
It can be generated uniformly and deterministically from $p$, $\eta$, $d$, $h$ and $N$ in time
\[
2^{\,2^{O_\eta(d)}(N+d+2)^{O_{p,\eta}(1)}} .
\]
\end{enumerate}
\end{theorem}

In (ii) the term exponent is a fixed constant, although $h$ may grow linearly in $d$, up to any fixed saving from the full scope.
The proof shows that the lower bound on $d$ in (ii) depends only on $\eta$, and not on $N$, $h$ or $m$.
This is used in the proof of \cref{src:10.1:thm1}, where the degrees below this bound form a bounded range and are treated by \cref{src:8.1}.
The proof uses a tree of contractions, and it does not use fast matrix multiplication.

There are two kinds of stages, and the advice has two parts accordingly.
For alphabets above a fixed threshold $M_*$ the labels are padded to a power of two and written in digits of several bits, and a stage contracts one digit of every group.
For alphabets below $M_*$ padding would cost a factor $2^d$ that the saving cannot absorb.
There the $d$ groups are divided into a bounded number of classes, and a stage contracts all groups of one class.
The families for the first kind of stage are treated in \cref{app:PF:lem3}, and those for the second kind in \cref{app:PF:lem5}.

\subsubsection{Probe families over one field}

Throughout this subsection $E$ is the extension of $\F_p$ whose number of elements $Q$ is the least power of $p$ that is at least $2d$.
We represent $E$ as a quotient of $\F_p[X]$ by an irreducible polynomial.
Such a polynomial is found by listing the monic polynomials of the required degree and dividing each by all monic polynomials of at most half that degree, at a cost polynomial in $d$ for fixed $p$.
An element of $E$ has $O_p(\log(2d))$ bits.
We put
\begin{equation}\label{eq:PF:A}
A=\Bigl\lceil C_1\bigl(Nd\log_2(2Q)+Nd\log_2(2d)+1\bigr)\Bigr\rceil ,
\end{equation}
where $C_1$ is the absolute constant of \cref{src:10.1:lem2}.
Since $Q<2pd$, we have $A\le C_pN(d+2)^2$ for a constant $C_p$, and in particular $A=(N+d+2)^{O_p(1)}$.

The families that make up the advice are those of \cref{src:10.1:lem2}.
We restate that lemma in the form in which it is used here, with one field and one constant for all numbers of groups up to $d$.

\begin{lemma}\label{app:PF:lem1}
Let $1\le n\le d$, $k\ge1$ and $q\ge2$ be integers.
There is a family $\Lambda(n,q,k)$ of at most $Aq^k$ rank-one probes over $E$ on $n$ groups of alphabet $q$ that hits every nonzero tensor on these groups which is a sum of at most $N$ partition products with all scopes of size at most $k$ and all factor entries in $E$.
The family is found by a deterministic exhaustive search, without any oracle for zero testing, in time polynomial in
\begin{equation}\label{eq:PF:search}
n^{Nn}\,Q^{Nnq^{k}}\cdot Q^{nq} .
\end{equation}
\end{lemma}

\begin{proof}
Apply \cref{src:10.1:lem2} with $s=n$, with $b=q$, with the scope bound $\min(k,n)$ and with the field $E$, which has $Q\ge2d\ge2n$ elements.
The constant of that lemma is $\lceil C_1(Nn\log_2(2Q)+Nn\log_2(2n)+1)\rceil\le A$, and $q^{\min(k,n)}\le q^k$.
The search of that lemma takes time polynomial in $n^{Nn}Q^{Nnq^{\min(k,n)}}\cdot Q^{nq}$, which is at most \eqref{eq:PF:search}.
\end{proof}

The factor entries in \cref{app:PF:lem1} range over all of $E$, and not only over $\F_p$.
This is needed below, because after a contraction with a probe over $E$ the factor tables no longer have their entries in $\F_p$.

\subsubsection{Contraction trees along digit levels}

We describe the tree of contractions for an alphabet that is a product of digits.
Let $M=q_1q_2\cdots q_r$ with integers $q_j\ge2$, and identify a label in $[M]$ with its tuple of digits $(x_1,\dots,x_r)$, $x_j\in[q_j]$, by a fixed bijection.
A tensor on $d$ groups of alphabet $M$ is then a tensor on the $dr$ digit coordinates $(g,j)$, where $g$ is a group and $j$ a digit level, and the coordinate $(g,j)$ has alphabet $q_j$.
A factor table on a block $B$ is a table on the coordinates $(g,j)$ with $g\in B$.
For each level $j$ let $\Lambda_j=\Lambda(d,q_j,h)$ be the family of \cref{app:PF:lem1} for $d$ groups of alphabet $q_j$ and scopes of size at most $h$.

The tree has $r$ stages.
Its root is the input $F$, regarded as a tensor over $E$ on $d$ groups of alphabet $M$.
At stage $j$ every node produced by stage $j-1$ receives one child for each probe of $\Lambda_j$.
The child is the contraction of the node with this probe on the coordinates $(g,j)$, $g\in[d]$.
A node produced by stage $j$ is thus a tensor on the coordinates $(g,i)$ with $i>j$.
It is stored as $N$ partition products with the original partitions $\pi_a$, and its factor with index $(a,B)$ is a table over $E$ on the coordinates $(g,i)$ with $g\in B$ and $i>j$.
After stage $r$ every node is a scalar, and we call these scalars the leaves.

\begin{lemma}\label{app:PF:lem2}
For the tree just described the following hold.
\begin{enumerate}[label=(\alph*)]
\item $F=0$ if and only if every leaf is zero.
\item Forming all nodes of stage $j$ costs at most
\begin{equation}\label{eq:PF:stage-cost}
\poly(N,d)\,\Bigl(\prod_{i=1}^{j}Aq_i^{h}\Bigr)\Bigl(\prod_{i=j}^{r}q_i\Bigr)^{h}
=\poly(N,d)\,A^{j}\,M^{h}\,q_j^{h}
\end{equation}
operations in $E$.
\item From a nonzero leaf, a nonzero coefficient of $F$ is found with $\poly(N,d,r,\max_jq_j)\,M^h$ operations in $E$.
\end{enumerate}
\end{lemma}

\begin{proof}
For (a), consider a node produced by stage $j-1$.
By \cref{src:10.1:lem3}(i) its contraction with a probe on the coordinates of level $j$ is computed factor by factor, and it is again a sum of $N$ partition products with the partitions $\pi_a$.
The factors can be contracted independently because the scope of a factor is disjoint from the scopes of the other factors of its term.
Fix the values of all coordinates of levels above $j$.
The slice of the node on the coordinates of level $j$ is a tensor on $d$ groups of alphabet $q_j$.
It is a sum of at most $N$ partition products with the partitions $\pi_a$, whose scopes have at most $h$ groups, and its factor entries lie in $E$.
So $\Lambda_j$ hits every such slice that is not zero.
By \cref{src:10.1:lem3}(ii) the node is zero if and only if all its children are zero.
Induction over the stages gives (a).
The argument considers one nonzero slice of a parent at a time, and it does not require one probe that works for all slices.
It is not necessary to know which branch is nonzero before the leaves are evaluated.

For (b), stage $j$ produces at most $\prod_{i\le j}Aq_i^h$ nodes.
Each of them is computed from its parent, a node produced by stage $j-1$, whose factor tables have at most $(\prod_{i\ge j}q_i)^{h}$ entries.
The contraction of one factor table on a block $B$ with the vectors of a probe is a sum over the entries of the table, and each entry is multiplied by $\abs{B}\le d$ components of the probe.
A node has at most $Nd$ factors.
This gives the left side of \eqref{eq:PF:stage-cost}, and the two products combine to $A^jM^hq_j^h$.
The digit $q_j$ occurs twice in the bound.
The stage pays for the whole table of the parent of every child, and it pays for the number of new children.
Even so the exponent is $h$ plus the contribution of a single digit, and not $2h$.
The same family $\Lambda_j$ is used at every node of stage $j$.
The tree can be traversed depth first, so that the nodes need not all be stored.

For (c), a leaf is the contraction of $F$ with the rank-one probe on all $dr$ digit coordinates that consists of the probes chosen on the path from the root.
By \cref{src:10.1:lem4} we replace its vectors by standard coordinate vectors, one coordinate at a time, and keep the contraction nonzero.
A coordinate of level $j$ has $q_j$ candidates.
Each candidate is a contraction of $F$ with a rank-one probe, which is computed from the original factor tables at a cost of $\poly(N,d)\,M^h$ operations.
There are $dr$ coordinates, which gives the bound.
The coefficient that is found is nonzero in $F$ as a tensor over $E$, and the entries of $F$ lie in $\F_p$.
\end{proof}

\subsubsection{Large alphabets}

For a general alphabet $m$ we pad to a power of two, as in \cref{sec:src:10.1.4}.
Put $L=\lceil\log_2m\rceil$ and $M=2^L$, so that $m\le M<2m$, and set every factor entry that involves a label outside the original alphabet to zero.
The padded tensor is zero if and only if the original one is zero, and a nonzero coefficient of the padded tensor has valid labels.
A label in $[M]$ is a string of $L$ bits.

The size of the digits is chosen independently of $m$.
Let
\begin{equation}\label{eq:PF:digit-size}
t=\max\Bigl\{1,\ \Bigl\lceil\frac{8\log_2A}{\eta d}\Bigr\rceil\Bigr\},\qquad q=2^{t}.
\end{equation}
We cut the $L$ bits of a label into consecutive digits of $t$ bits each, except that the last digit may be shorter.
There are $r=\lceil L/t\rceil$ digits, the digit at level $j$ has an alphabet $q_j=2^{i}$ with $1\le i\le t$, and $M=q_1\cdots q_r$.
If $t\ge L$ there is a single digit, of alphabet $M$.

\begin{lemma}\label{app:PF:lem3}
With the choice \eqref{eq:PF:digit-size} the following hold.
\begin{enumerate}[label=(\alph*)]
\item We have
\begin{equation}\label{eq:PF:digit-est}
A^{r}\le A\,M^{\eta d/8},\qquad q^{h}\le2^{h}A^{8h/(\eta d)}\le2^{d}A^{8/\eta},\qquad q\le2A^{8/\eta}.
\end{equation}
\item Given the families $\Lambda(d,2^{i},h)$ for $1\le i\le t$, the tree of \cref{app:PF:lem2} for the padded input is a deterministic zero test with witness for the original input, and its time is at most
\begin{equation}\label{eq:PF:large-time}
\poly_{p,\eta}(N,d,\log(2m))\;2^{d}\,M^{h+\eta d/8}.
\end{equation}
\item Let $M_*=2^{\lceil32/\eta\rceil}$.
For every $m\ge M_*$ the bound \eqref{eq:PF:large-time} is at most
\[
\poly_{p,\eta}(N,d,\log(2m))\,m^{(1-13\eta/16)d}.
\]
\item The $t$ families of (b) have a total length of at most
\begin{equation}\label{eq:PF:digit-advice}
t\,A\,d\,q^{h+1}\cdot O_p(\log(2d))=2^{O(d)}\,(N+d+2)^{O_{p,\eta}(1)}
\end{equation}
bits.
\end{enumerate}
\end{lemma}

\begin{proof}
For (a), we have $r\le L/t+1$ and $t\ge8\log_2A/(\eta d)$, hence
\[
A^{r}\le A\cdot2^{(L/t)\log_2A}\le A\cdot2^{L\eta d/8}=A\,M^{\eta d/8}.
\]
Also $t\le1+8\log_2A/(\eta d)$, so $q=2^t\le2A^{8/(\eta d)}\le2A^{8/\eta}$ and $q^h\le2^hA^{8h/(\eta d)}$, which is at most $2^dA^{8/\eta}$ because $h\le d$.
These formulas hold also when $t>L$ and there is only one short digit: then $r=1$ and $q_1=M\le q$.

For (b), every digit alphabet $q_j$ is one of the numbers $2^{i}$, $1\le i\le t$, so the families $\Lambda_j$ of the tree are among the given ones.
The test is correct by \cref{app:PF:lem2}(a) and by the properties of the padding.
By \eqref{eq:PF:stage-cost}, with $q_j\le q$ and $j\le r$, and by \eqref{eq:PF:digit-est}, the cost of one stage is at most
\[
\poly(N,d)\,A^{r}M^{h}q^{h}\le\poly(N,d)\,A^{1+8/\eta}\;2^{d}\,M^{h+\eta d/8}
\]
operations in $E$.
There are $r\le L$ stages.
The factor $A^{1+8/\eta}$ is polynomial in $N$ and $d$ for fixed $p$ and $\eta$, and so is $q$.
An operation in $E$ costs a number of bit operations that is polynomial in $\log(2d)$.
Reading and padding the input costs $\poly(N,d)\,M^h$.
By \cref{app:PF:lem2}(c) the extraction of a witness costs $\poly(N,d,r,q)\,M^h$ operations, and the coefficient that it finds in the padded tensor is a nonzero coefficient of the original input.
The sum of these costs is at most \eqref{eq:PF:large-time}.

For (c), we use $M<2m$ and $h+\eta d/8\le(1-7\eta/8)d\le d$:
\[
2^{d}\,M^{h+\eta d/8}\le2^{d}\cdot2^{d}\,m^{(1-7\eta/8)d}.
\]
For $m\ge M_*$ we have $m^{\eta d/16}\ge2^{(32/\eta)(\eta d/16)}=2^{2d}$, so the two powers of $2$ together are at most $m^{\eta d/16}$.

For (d), the family $\Lambda(d,2^{i},h)$ has at most $A\,2^{ih}\le Aq^h$ probes, a probe has $d\,2^{i}\le dq$ entries in $E$, and an entry has $O_p(\log(2d))$ bits.
Summing over $i\le t$ gives the left side of \eqref{eq:PF:digit-advice}.
By \eqref{eq:PF:digit-est} we have $q^{h+1}\le2^{d+1}A^{16/\eta}$, and $t\le1+8\log_2A/\eta$.
So the left side is $2^{O(d)}$ times a polynomial in $N$ and $d$.
\end{proof}

The families of \cref{app:PF:lem3} are shared among all digit levels, all branches of the tree and all original alphabets.
No family for the alphabet $m$ itself occurs.
This is what makes the advice independent of the alphabet.

\subsubsection{Bounded alphabets}

Let $2\le m<M_*$, with $M_*=2^{\lceil32/\eta\rceil}$ as in \cref{app:PF:lem3}.
For such an alphabet the factor $2^{2d}$ lost by padding is not small compared with $m^{\eta d}$, and we need a separate argument.
We keep the alphabet $m$ and split the work into stages in a different way: the groups are divided into a fixed number of classes, and a stage contracts all groups of one class.
The classes are chosen so that every input block has about its fair share of groups in every class.
The scopes of the slice on one class are then about $h/r_0$ for $r_0$ classes, and a family for that class has about $m^{h/r_0}$ probes.

Fix the integer $r_0=\lceil8/\eta\rceil$, a rational number $\beta$ with $0<\beta\le\eta/(16r_0)$, and $c=\beta^2/4$.
These constants depend only on $\eta$.

If the number $K$ of distinct partitions is large, dense enumeration suffices.
Suppose that $K>2^{\lfloor cd\rfloor}$.
Then $N\ge K>2^{cd-1}$, so $d<\log_2(2N)/c$, and since $m<M_*$,
\begin{equation}\label{eq:PF:dense}
m^{\eta d/2}<M_*^{\eta d/2}<(2N)^{\eta\log_2(M_*)/(2c)} .
\end{equation}
Computing all $m^d$ coefficients from the factor tables costs $\poly(N,d)\,m^{d}$, and by \eqref{eq:PF:dense} this is $m^{(1-\eta/2)d}$ times a polynomial in $N$ and $d$ whose degree depends only on $\eta$.
The comparison of $K$ with $2^{\lfloor cd\rfloor}$ involves integers only.

In the other case we construct the classes.

\begin{lemma}\label{app:PF:lem4}
There is a number $d_1$ depending only on $\eta$ with the following property.
If $d\ge d_1$ and $K\le2^{cd}$, one can find deterministically, in a number of bit operations polynomial in $N$ and $d$, a division of the $d$ groups into classes $P_1,\dots,P_{r_0}$, some of which may be empty, such that
\begin{equation}\label{eq:PF:class-balance}
\Bigl\lvert\,\abs{B\cap P_j}-\frac{\abs{B}}{r_0}\Bigr\rvert\le\beta d
\qquad\text{for every input block $B$ and every $j$.}
\end{equation}
\end{lemma}

The proof assigns the classes at random and then removes the randomness by the method of conditional expectations, as in the proof of \cref{src:10.1:lem1}.
Here the counts are binomial, and a union bound over all blocks is affordable because the tolerance $\beta d$ is linear in $d$.

\begin{proof}
Assign to every group a class in $[r_0]$, independently and uniformly.
For an input block $B$ and a class $j$ the count $X=\abs{B\cap P_j}$ is a sum of $\abs{B}$ independent Bernoulli variables of mean $1/r_0$.
We call the pair $(B,j)$ bad if $\abs{X-\abs{B}/r_0}>\beta d$.
By the bound on the moment generating function of one centered Bernoulli variable in the proof of \cref{src:10.1:lem1}, we have $\mathbb{E}\,e^{\lambda(X-\abs{B}/r_0)}\le e^{\abs{B}\lambda^2/8}$ for every real $\lambda$.
The exponential Markov bound with $\lambda=\pm4\beta d/\abs{B}$ gives
\[
\Pr\Bigl[\,\bigl\lvert X-\abs{B}/r_0\bigr\rvert>\beta d\Bigr]\le2e^{-2\beta^2d^2/\abs{B}}\le2e^{-2\beta^2d},
\]
where the last step uses $\abs{B}\le d$.
There are at most $Kd$ distinct input blocks, hence at most $Kdr_0$ pairs.
Since $K\le2^{cd}=e^{(\ln2)\beta^2d/4}$, the expected number of bad pairs is at most
\[
2dr_0\,e^{-(2-(\ln2)/4)\beta^2d},
\]
which is less than $1$ for all $d\ge d_1$, where $d_1$ depends only on $r_0$ and $\beta$.

We now assign the classes to the groups one group after the other.
Suppose that some groups have been assigned.
For a pair $(B,j)$ the count is then a known number $f$ of assigned groups of $B$ in class $j$ plus a binomial variable with $u$ trials and success probability $1/r_0$, where $u$ is the number of unassigned groups of $B$.
The conditional probability that the pair is bad is the rational number
\[
\sum_{y}\binom{u}{y}\Bigl(\frac1{r_0}\Bigr)^{y}\Bigl(1-\frac1{r_0}\Bigr)^{u-y},
\]
where $y$ runs over the integers in $[0,u]$ with $\abs{f+y-\abs{B}/r_0}>\beta d$.
The sum of these probabilities over all pairs is the conditional expectation of the number of bad pairs.
For the next group we compute this conditional expectation for each of the $r_0$ possible classes and choose a class for which it is smallest.
The current expectation is the average of the $r_0$ values, so it never increases.
At the end it equals the number of bad pairs, which is an integer, and it is less than $1$.
So no pair is bad, which is \eqref{eq:PF:class-balance}.
All denominators divide $r_0^{d}$, so the arithmetic takes polynomially many bit operations.
The conditional expectations concern the supplied blocks only, and the factor tables are not read.
\end{proof}

We now contract one class at a time.
Put
\begin{equation}\label{eq:PF:k0}
k_0=\Bigl\lceil\frac{h}{r_0}+\beta d\Bigr\rceil .
\end{equation}
The tree has one stage for each nonempty class, in the order $P_1,\dots,P_{r_0}$.
Its root is the input, regarded as a tensor over $E$ on $d$ groups of alphabet $m$, with no padding.
At the stage of the class $P_j$ every current node receives one child for each probe of the family $\Lambda(\abs{P_j},m,k_0)$ of \cref{app:PF:lem1}, namely its contraction with this probe on the groups of $P_j$.
After the last stage the nodes are scalars.

\begin{lemma}\label{app:PF:lem5}
Let $2\le m<M_*$, and let $P_1,\dots,P_{r_0}$ satisfy \eqref{eq:PF:class-balance}.
For the tree just described the following hold.
\begin{enumerate}[label=(\alph*)]
\item $F=0$ if and only if every leaf is zero.
\item Forming all nodes of the tree costs at most
\begin{equation}\label{eq:PF:class-cost}
\poly(N,d)\;A^{r_0}\;m^{\,h+h/r_0+(2r_0-1)\beta d+r_0}
\end{equation}
operations in $E$.
\item If $d\ge4r_0/\eta$, the exponent of $m$ in \eqref{eq:PF:class-cost} is at most $(1-\eta/2)d$.
\item From a nonzero leaf, a nonzero coefficient of $F$ is found with $\poly(N,d)\,m^h$ operations in $E$.
\end{enumerate}
\end{lemma}

\begin{proof}
For (a), consider a node before the stage of $P_j$ and fix the values of the groups in the later classes.
The slice of the node on the groups of $P_j$ is a sum of at most $N$ partition products over $E$, and the scopes of the term $a$ are the nonempty sets $B\cap P_j$ with $B\in\pi_a$.
A block $B$ with $B\cap P_j=\emptyset$ contributes a scalar factor, which is absorbed into another factor of the term.
By \eqref{eq:PF:class-balance} and $\abs{B}\le h$ every scope has at most $h/r_0+\beta d\le k_0$ groups.
So $\Lambda(\abs{P_j},m,k_0)$ hits the slice if it is not zero, and \cref{src:10.1:lem3} shows, as in the proof of \cref{app:PF:lem2}, that the node is zero if and only if all its children are zero.
An empty class has no stage, which only decreases the work.

For (b), suppose that the classes $P_1,\dots,P_{j-1}$ have been contracted.
By \eqref{eq:PF:class-balance} a factor on an input block $B$ has lost at least $(j-1)(\abs{B}/r_0-\beta d)$ groups, so it is a table on at most
\[
\Bigl(1-\frac{j-1}{r_0}\Bigr)\abs{B}+(j-1)\beta d\le\Bigl(1-\frac{j-1}{r_0}\Bigr)h+(j-1)\beta d
\]
groups.
The stage of $P_j$ produces at most $(Am^{k_0})^{j}$ nodes, and each of them is computed from the factor tables of its parent, as in the proof of \cref{app:PF:lem2}(b).
With $k_0\le h/r_0+\beta d+1$ the exponent of $m$ in the cost of this stage is at most
\[
j\Bigl(\frac{h}{r_0}+\beta d+1\Bigr)+\Bigl(1-\frac{j-1}{r_0}\Bigr)h+(j-1)\beta d
=h+\frac{h}{r_0}+(2j-1)\beta d+j .
\]
Since $j\le r_0$, and since there are at most $r_0$ stages, this gives \eqref{eq:PF:class-cost}.

For (c), we have $h\le(1-\eta)d$, then $h/r_0\le\eta d/8$ because $r_0\ge8/\eta$, and $(2r_0-1)\beta d\le\eta d/8$ because $\beta\le\eta/(16r_0)$.
So the exponent is at most $(1-3\eta/4)d+r_0$, and $r_0\le\eta d/4$.

For (d) we apply \cref{src:10.1:lem4} to the rank-one probe on all $d$ groups that consists of the probes on the path to the leaf.
There are $d$ groups with $m<M_*$ candidates each, and each candidate is a contraction of the original factor tables, at a cost of $\poly(N,d)\,m^h$ operations.
\end{proof}

\subsubsection{Proof of the theorem}

\begin{proof}[Proof of \cref{app:PF:advice}]
The advice is a list of families of \cref{app:PF:lem1}, in the following order.
The first part contains, for $m'=2,3,\dots,M_*-1$ in increasing order, the families $\Lambda(n,m',k_0)$ for $n=1,\dots,d$, with $k_0$ from \eqref{eq:PF:k0}.
The second part contains the families $\Lambda(d,2^{i},h)$ for $i=1,\dots,t$, with $t$ from \eqref{eq:PF:digit-size}.
The first part contains a family for every $n\le d$ because the sizes of the classes of \cref{app:PF:lem4} depend on the supplied partitions and are not known when the advice is made.
The field $E$ and the numbers $A$, $t$, $r_0$, $\beta$, $k_0$ and $M_*$ are determined by $p$, $\eta$, $d$, $h$ and $N$.
So the advice depends only on these five parameters, and it consists of hitting families for whole classes of tensors.

We bound its length.
A family $\Lambda(n,m',k_0)$ of the first part has at most $A(m')^{k_0}$ probes, a probe has $nm'$ entries, and an entry has $O_p(\log(2d))$ bits.
So the families of the first part for the alphabets up to $m'$ have a total length of at most
\begin{equation}\label{eq:PF:prefix-length}
m'\cdot d\cdot A\,(m')^{k_0}\cdot dm'\cdot O_p(\log(2d))=\poly_{p}(N,d)\,(m')^{k_0+2}
\end{equation}
bits.
For $m'<M_*$ we have $(m')^{k_0+2}\le2^{\lceil32/\eta\rceil(k_0+2)}$, and $k_0+2\le h/r_0+\beta d+3\le d+3$.
Hence the first part has length $2^{O_\eta(d)}\poly_p(N,d)$.
The second part has length $2^{O(d)}(N+d+2)^{O_{p,\eta}(1)}$ by \eqref{eq:PF:digit-advice}.
This proves (i).

For (ii), let $d_0$ be a number, depending only on $\eta$, such that for $d\ge d_0$ we have $d\ge d_1$ with $d_1$ from \cref{app:PF:lem4}, then $d\ge4r_0/\eta$, and
\begin{equation}\label{eq:PF:prefix-small}
k_0+2\le\Bigl(\frac{\eta}{8}+\frac{\eta}{16r_0}\Bigr)d+3\le\Bigl(1-\frac{\eta}{2}\Bigr)d .
\end{equation}
Let $d\ge d_0$.
The algorithm constructs $E$ and distinguishes three cases.

Suppose that $m\ge M_*$.
The algorithm reads the entire advice and runs the tree of \cref{app:PF:lem3}(b) with the families of the second part.
By \cref{app:PF:lem3}(c) its time is within the claimed bound, with slack in the exponent.
Reading the second part costs at most \eqref{eq:PF:digit-advice}, which is absorbed by \eqref{eq:PF:large-time} and its polynomial factor.
Reading the first part costs at most a polynomial times $M_*^{k_0+2}\le m^{k_0+2}$ by \eqref{eq:PF:prefix-length}, which is within the bound by \eqref{eq:PF:prefix-small}.

Suppose that $m<M_*$ and $K>2^{\lfloor cd\rfloor}$.
The algorithm uses no advice and lists all coefficients; by \eqref{eq:PF:dense} this is within the claimed bound, and a nonzero coefficient is found directly.

Suppose that $m<M_*$ and $K\le2^{\lfloor cd\rfloor}$.
The algorithm computes the classes of \cref{app:PF:lem4}.
It reads the first part of the advice up to the families for the alphabet $m$, which costs at most a polynomial times $m^{k_0+2}$ by \eqref{eq:PF:prefix-length}, and it does not read further.
It runs the tree of \cref{app:PF:lem5} with the families $\Lambda(\abs{P_j},m,k_0)$.
By \cref{app:PF:lem5} the test is correct, it returns a witness, and its cost is at most a polynomial in $N$ and $d$ times $A^{r_0}\,m^{(1-\eta/2)d}$ operations in $E$.
The factor $A^{r_0}$ is polynomial in $N$ and $d$, so the term exponent is a constant that depends only on $p$ and $\eta$.

In all cases the advice is read sequentially and the retrieved families and the input tables are then used with ordinary array indexing, so no random access to the advice is needed.
The arithmetic in $E$ has a bit overhead polynomial in $\log(2d)$.
This proves (ii).

For (iii), we generate every family of the advice by the search of \cref{app:PF:lem1}.
The search lists all representations by at most $N$ partition products with entries in $E$, marks the nonzero ones by evaluating all entries of their dense tensors, lists all rank-one probes, and repeatedly selects a probe that hits the largest number of the representations that remain.
It uses no oracle, also not for deciding whether a representation is zero.
By \eqref{eq:PF:search}, with $n\le d$ and $Q<2pd$, the logarithm of its cost for a family $\Lambda(n,q',k)$ is
\begin{equation}\label{eq:PF:search-log}
O_p\bigl(Nd\,(q')^{k}\log(2d)+dq'\log(2d)+Nd\log(2d)\bigr).
\end{equation}
For the families of the second part we have $k=h$ and $q'\le q$, with $q^h\le2^dA^{8/\eta}$ and $q\le2A^{8/\eta}$ by \eqref{eq:PF:digit-est}.
For the families of the first part we have $q'<M_*$ and $k=k_0$, and $M_*^{k_0}=2^{O_\eta(d)}$.
In both cases \eqref{eq:PF:search-log} is $2^{O_\eta(d)}(N+d+2)^{O_{p,\eta}(1)}$.
The number of families is polynomial in $N$ and $d$.
So the whole advice is generated in the time stated in (iii).
\end{proof}

\subsubsection{A uniform test for very large alphabets}

The theorem gives a uniform deterministic algorithm on all inputs: its time is the bound of \cref{app:PF:advice}(ii) plus the additive cost of \cref{app:PF:advice}(iii).
The additive cost does not depend on the alphabet, so it is absorbed when the alphabet is large enough.

\begin{corollary}\label{app:PF:cor1}
Fix $p$ and $\eta$ as in \cref{app:PF:advice}.
There are constants $C_\eta$ and $C_{p,\eta}$ such that on the promise
\begin{equation}\label{eq:PF:very-large}
\log_2m\ \ge\ 2^{C_\eta d}\,(N+d+2)^{C_{p,\eta}}
\end{equation}
there is a uniform deterministic zero test with witness, which uses no advice, in time $\poly_{p,\eta}(N,d,\log(2m))\,m^{(1-\eta/2)d}$, at every admissible scope bound $h\le(1-\eta)d$.
\end{corollary}

\begin{proof}
Choose the constants so that the right side of \eqref{eq:PF:very-large} is at least $\lceil32/\eta\rceil$ and at least the exponent of $2$ in \cref{app:PF:advice}(iii).
Then $m\ge M_*$, and only the second part of the advice is needed.
Generating it costs at most $2^{\log_2m}=m$.
With these families the test of \cref{app:PF:lem3} has time at most $\poly_{p,\eta}(N,d,\log(2m))\,m^{(1-13\eta/16)d}$.
The additional cost $m$ is within the claimed bound, because $(1-\eta/2)d\ge1$.
\end{proof}

The promise \eqref{eq:PF:very-large} is the requirement on very large alphabets that \cref{src:10.1:cor1}(ii) weakens.
Its right side contains a factor that is exponential in the degree.

The proof shows which parts of the algorithm are uniform.
The division into classes, the padding, the contractions of the factor tables, the traversal of the tree and the extraction of a witness are deterministic and need no advice.
The only parts that are not constructed efficiently are the hitting families of \cref{app:PF:lem1}: the families for the digits of at most $t$ bits, where $q=2^t\le2A^{8/(\eta d)}$ by the proof of \cref{app:PF:lem3}(a), and the families for the bounded alphabets.
So it would suffice to construct these families within the desired budget, as a black box that works for every tensor of the class, and not only for one input.
For instance, a construction of all of them in time $2^{O_{p,\eta}(d)}\poly_{p,\eta}(N,d)$ would give a uniform test with polynomial dependence on $N$ for all sufficiently large alphabets, after $M_*$ is enlarged so that this exponential is absorbed.
The proof does not provide such a construction.
For alphabets of moderate size, with $N$ polynomial in $m$, the cost of \cref{app:PF:advice}(iii) is far outside the uniform target of \cref{src:10.1}, and the theorem makes no uniform claim there.
The probes are defined over an extension of $\F_p$, and the test does not produce a quotient by $p$ of an integer input.

\subsection{Arbitrary blocks of fixed size}
\label{app:PF:fixed-size}

The second row of \cref{tab:S15a:regimes} concerns partitions whose blocks have bounded size, and more generally partitions in which the blocks of bounded size cover a fixed fraction of the groups.
As in \cref{sec:src:10.6}, we call the number of groups that lie in blocks of size at most $b$ the small-scope mass of a partition at threshold $b$.
The row stands for five results, which we prove in this order.
\begin{enumerate}[label=(\arabic*)]
\item \Cref{app:PF:thm2,app:PF:cor2}: if all blocks have size at most $h$, a nonzero input has a nonzero contraction in which all but a few groups are contracted with one fixed vector.
Testing these contractions saves half of the exponent of the alphabet, with term exponent $O_p(h^2\log(2m))$, and with a constant term exponent when $h^2\log N$ is at most a small multiple of $d$.
\item \Cref{app:PF:eligible}: the same method when only a fraction $\delta$ of the groups of every term lies in blocks of size at most $b$, and the other blocks are arbitrary admissible blocks.
This is the theorem for eligible blocks to which \cref{sec:src:10.6} compares \cref{src:10.6:thm1}.
\item \Cref{app:PF:prop1}: an explicit hitting family, over a fixed finite field, for tensors on $O(\log N)$ binary groups whose partitions have small-scope mass at a fixed threshold.
\item \Cref{app:PF:prop2}: for a fixed threshold, a zero test whose dependence on $N$ is polynomial for every alphabet and every sufficiently large degree, by an explicit fractional cut.
\item \Cref{app:PF:thm3}: the prefix method, which works over every field and covers all partitions with blocks of size at most $h$ as long as $(h-2)/(2(h-1))<1/\omega$ for an exponent $\omega$ of square matrix multiplication.
This allows $h=4$ with the exponent of Strassen and $h=7$ with any exponent below $12/5$.
\end{enumerate}
The uniform algorithms for small mass with a fixed saving that the table mentions are (1), (2) and (4), together with \cref{src:10.6:thm1} for a growing threshold.
The original prefix method of the table is (5).
In (1) to (4) the factor tables have entries in $\F_p$, as everywhere in \cref{sec:src:10}.

\subsubsection{Contractions of small support}

We begin with partitions all of whose blocks are small.
The idea is to contract most groups with one fixed vector.
Choose for every group $i$ a vector $v_i$ over an extension $E$ of $\F_p$, and call it the base vector of the group.
If a contraction of $F$ in which the groups of a set $J$ carry standard coordinate vectors, and all other groups carry their base vectors, is nonzero for a set $J$ that is as small as possible, then the standard vectors on $J$ can be shifted by arbitrary multiples of the base vectors without changing the value.
For a term whose factors are all nonzero at the base vectors, a random shift makes each factor that meets $J$ vanish with probability about $1/Q$.
If $J$ met many blocks of every term, some shift would make all terms vanish at once, which contradicts the invariance.
So $J$ meets few blocks of some term, and when the blocks are small $J$ is small.
A deterministic algorithm cannot make all factors of all terms nonzero at one base over a small field.
It is enough that every term has few factors that vanish at the base, and this can be arranged by a potential argument.

The lemmas are stated in a form that also serves \cref{app:PF:eligible}, where only some blocks are small.
Fix an integer $b\ge1$.
We call a block eligible if its size is at most $b$, and we use the same word for the factor on that block.
A term with a factor table that is identically zero is zero.
Such terms are found by reading the tables, and they are removed.
So we assume in this part and in the next that no factor table of the input is zero.
If no term is left, then $F=0$.

Let $E$ be a finite extension of $\F_p$ with $Q$ elements.
For vectors $v_1,\dots,v_d\in E^m$, one for each group, the value at the base of a factor $f_{a,B}$ is its contraction with the vectors $v_i$, $i\in B$.
We call an eligible factor good if its value at the base is nonzero, and bad otherwise.

\begin{lemma}\label{app:PF:lem6}
Let $b\ge1$ and let $E$ have $Q\ge2b$ elements.
One can compute deterministically nonzero vectors $v_1,\dots,v_d\in E^m$ such that every term has at most
\begin{equation}\label{eq:PF:B0}
B_0=\lceil\log_2N\rceil+\lceil2d/Q\rceil
\end{equation}
bad eligible factors.
The computation uses $\poly(N,d,Q,m)\,m^{b}$ operations in $E$ and on rational numbers whose numerators and denominators have $O((d+m)\log Q+\log(N+1))$ bits.
\end{lemma}

The proof assigns a weight to every eligible factor and follows the sum over the terms of the products of these weights.
A random choice of the next base vector does not increase this sum in expectation, and the expectation can be computed exactly while the vector is chosen one coordinate at a time.

\begin{proof}
The vectors are chosen one group after the other, in any order.
During this process we keep for every eligible factor its partially contracted table, that is, the contraction of $f_{a,B}$ with the vectors already chosen for groups of $B$.
It is a table on the groups of $B$ that have not been treated.
We call the factor dead if this table is zero and live otherwise.
A dead factor stays dead.
Factors that are not eligible take no part in this proof.

A live eligible factor with $k$ remaining groups has the weight $1+k/Q$.
A dead eligible factor has the weight $2$, also after all its groups have been treated.
A live factor with no remaining group is a nonzero scalar, of weight $1$.
The potential is
\[
\Psi=\sum_{a=1}^{N}\ \prod_{B\in\pi_a,\ \abs{B}\le b}w_{a,B},
\]
where $w_{a,B}$ is the current weight and an empty product is $1$.
At the start all eligible factors are live, because no table is zero.
The sizes of the blocks of one term add up to $d$, and $1+x\le e^{x}$, so each product is at most $e^{d/Q}$ and
\begin{equation}\label{eq:PF:potential}
\Psi\le Ne^{d/Q}.
\end{equation}

Consider the step for a group $i$, and take $v\in E^m$ uniformly at random.
In each term at most one eligible factor contains $i$.
Suppose that it is live, with $k$ remaining groups and with the current table $g$.
Its contraction with $v$ on the group $i$ is $L(v)=\sum_{y\in[m]}v[y]\,g_y$, where $g_y$ is the slice of $g$ at the label $y$ of group $i$.
The map $L\colon E^m\to E^{m^{k-1}}$ is linear, and it is not zero because $g\neq0$.
Its kernel is a proper subspace, so the factor becomes dead with probability at most $1/Q$.
If it becomes dead its new weight is $2$, and otherwise it is $1+(k-1)/Q$, which is less than $2$ because $k\le b\le Q/2$.
The expected new weight is therefore at most
\begin{equation}\label{eq:PF:weight}
\frac2Q+\Bigl(1-\frac1Q\Bigr)\Bigl(1+\frac{k-1}{Q}\Bigr)=1+\frac kQ-\frac{k-1}{Q^2}\le1+\frac kQ .
\end{equation}
The weights of dead factors and of factors that do not contain $i$ do not change.
Since at most one eligible factor of each term involves the group $i$, the other weights in the product of a term do not depend on $v$.
By linearity of expectation, the expected value of the whole new potential is at most the current potential.
No independence between different terms is used.

We replace the random choice by a deterministic one, without listing the $Q^m$ vectors.
The coordinates of $v$ are fixed one at a time.
Suppose that some coordinates have been fixed, and write $v=(v_{\mathrm{fixed}},v_{\mathrm{free}})$ and, with the corresponding columns, $L=(L_{\mathrm{fixed}},L_{\mathrm{free}})$ for a live eligible factor that contains $i$.
Its contraction vanishes if and only if
\[
L_{\mathrm{free}}\,v_{\mathrm{free}}=-L_{\mathrm{fixed}}\,v_{\mathrm{fixed}} .
\]
For a uniformly random $v_{\mathrm{free}}$ the probability of this event is $0$ if the system is inconsistent.
Otherwise it is $Q^{-\rank L_{\mathrm{free}}}$, because the solutions form a coset of the kernel of $L_{\mathrm{free}}$.
The rank and the consistency are found by elimination on the matrix of $L$, which has $m$ columns and at most $m^{b-1}$ rows.
If $\varpi$ is this probability, the conditional expectation of the new weight of the factor is $2\varpi+(1-\varpi)(1+(k-1)/Q)$.
Multiplying it by the unchanged weights of the other eligible factors of its term and summing over the terms gives the conditional expectation of the new potential as a rational number.
For the next coordinate we try its $Q$ possible values and fix one for which this conditional expectation is smallest.
The average over the $Q$ values equals the current conditional expectation, so it never increases.
When all coordinates are fixed, the new potential is at most the old one.

If the vector obtained in this way is zero, we replace it by a standard coordinate vector.
The zero vector makes every live eligible factor on the group $i$ dead, of weight $2$, and with any other vector each of these factors has weight at most $2$.
So the replacement does not increase the potential.
The tables of the eligible factors that contain $i$ are now contracted with the chosen vector $v_i$, and the next group is treated.

At the end every eligible factor is a nonzero scalar of weight $1$, which is a good factor, or it is dead of weight $2$, which is a bad factor.
If the term $a$ has $\nu_a$ bad eligible factors, its product of weights is $2^{\nu_a}$.
By \eqref{eq:PF:potential} and the monotonicity of the potential,
\[
2^{\nu_a}\le\Psi\le Ne^{d/Q},
\qquad\text{so}\qquad
\nu_a\le\log_2N+\frac{d}{Q\ln2}\le\log_2N+\frac{2d}{Q},
\]
and $\nu_a\le B_0$ because $\nu_a$ is an integer.

For the cost, there are $d$ groups, $m$ coordinates, $Q$ candidate values and at most $N$ factors that contain a given group.
Each candidate requires one elimination for each such factor, on a matrix with $m$ columns and at most $m^{b-1}$ rows, which takes $\poly(m)\,m^{b}$ operations in $E$.
The weights are rational numbers with denominator $Q$, a term has at most $d$ factors, and the probabilities are $0$ or $Q^{-\rho}$ with $\rho\le m$.
So all numerators and denominators have $O((d+m)\log Q+\log(N+1))$ bits.
\end{proof}

The second ingredient is a count of the zeros of a polynomial of degree one in each variable.
We call a polynomial multiaffine if its degree in each variable is at most one.

\begin{lemma}\label{app:PF:lem7}
Let $k\ge1$ and let $P$ be a multiaffine polynomial in $k$ variables over a finite field $E$ with $Q$ elements, in which the coefficient of the product of all $k$ variables is not zero.
\begin{enumerate}[label=(\alph*)]
\item $P$ is nonzero at no fewer than $(Q-1)^{k}$ points of $E^{k}$.
\item $P$ vanishes at no fewer than $(Q-1)^{k-1}$ points of $E^{k}$.
So $P$ vanishes at a uniformly random point with probability at least $Q^{-1}(1-Q^{-1})^{k-1}$, and this is at least $1/(2Q)$ when $k\le Q/2$.
\end{enumerate}
\end{lemma}

\begin{proof}
Write $P=\alpha\,c_k+\beta$, where $\alpha$ and $\beta$ are multiaffine polynomials in the first $k-1$ variables and $c_k$ is the last variable.
The coefficient of the product of the first $k-1$ variables in $\alpha$ is the coefficient of the product of all variables in $P$, so it is not zero.
For (a) we use induction on $k$, where for $k=0$ the polynomial is a nonzero constant.
By induction $\alpha$ is nonzero at no fewer than $(Q-1)^{k-1}$ points of $E^{k-1}$.
At such a point $P$ is a polynomial of degree one in $c_k$.
It has one root, so it is nonzero at $Q-1$ values of $c_k$.
This proves (a).
For (b), at each of the points where $\alpha\neq0$ there is one value of $c_k$ at which $P$ vanishes.
The lower bound for the probability follows, and $(1-Q^{-1})^{k-1}\ge1-(k-1)/Q\ge1/2$ for $k\le Q/2$ by the inequality of Bernoulli.
The argument is valid in every characteristic, because a polynomial of degree one has one root over every field.
\end{proof}

The third lemma is the argument with the smallest support.
It allows a choice of the vectors that are used off the base, because the two theorems below make different choices.
For every group $i$ let $D_i\subset E^m$ be a finite set such that $v_i$ together with $D_i$ spans $E^m$.
For a set $J$ of groups and a choice $u=(u_i)_{i\in J}$ of vectors $u_i\in D_i$ we write $F\langle J,u\rangle$ for the contraction of $F$ with the vectors $u_i$ on the groups of $J$ and the base vectors $v_i$ on all other groups.
We call $J$ the support of this contraction.

\begin{lemma}\label{app:PF:lem8}
Let $b\ge1$, let $E$ have $Q\ge2b$ elements, and let $v_i$ and $D_i$ be as above.
Assume $F\neq0$.
\begin{enumerate}[label=(\alph*)]
\item Some contraction $F\langle J,u\rangle$ is nonzero.
\item Let $F\langle J,u\rangle\neq0$ with a support $J$ of the smallest possible size.
Then for all scalars $c_i\in E$, $i\in J$, the contraction of $F$ with the vectors $u_i-c_iv_i$ on $J$ and $v_i$ off $J$ equals $F\langle J,u\rangle$.
\item In the situation of (b), let $R>0$ be a real number with $Ne^{-R/(2Q)}<1$.
Then there is a term $a$ such that fewer than $R$ good eligible blocks of $\pi_a$ meet $J$.
\end{enumerate}
\end{lemma}

\begin{proof}
For (a), the contraction is a multilinear form on $(E^m)^d$.
Its values at the tuples of standard coordinate vectors are the coefficients of $F$, so it is not the zero form, and passing from $\F_p$ to $E$ does not change this.
A multilinear form that vanishes at all tuples taken from spanning sets is zero.
So the form is nonzero at some tuple $(x_i)$ with $x_i\in\{v_i\}\cup D_i$, and we let $J$ be the set of the groups with $x_i\neq v_i$.

For (b), expand the contraction multilinearly in the vectors $u_i-c_iv_i$.
It is the sum, over the subsets $I\subseteq J$, of
\[
\Bigl(\prod_{i\in J\setminus I}(-c_i)\Bigr)\,F\langle I,u|_I\rangle ,
\]
where $u|_I$ is the restriction of $u$ to $I$.
For $I\neq J$ the support $I$ is smaller than $J$, so $F\langle I,u|_I\rangle=0$ by the choice of $J$.
Only the summand with $I=J$ remains, and it is $F\langle J,u\rangle$.
This is an identity for every choice of the scalars.

For (c), suppose that in every term at least $R$ good eligible blocks meet $J$.
Choose the scalars $c_i$, $i\in J$, independently and uniformly in $E$.
Under the substitution of (b) the term $a$ becomes the product, over $B\in\pi_a$, of the contractions of the factors $f_{a,B}$ with the new vectors.
Let $B$ be a good eligible block that meets $J$ in $k\ge1$ groups.
The contraction of $f_{a,B}$ is a multiaffine polynomial in the $k$ scalars $c_i$, $i\in B\cap J$.
Its coefficient of the product of these scalars is $(-1)^k$ times the value of $f_{a,B}$ at the base, which is not zero.
Since $k\le b\le Q/2$, \cref{app:PF:lem7} shows that this factor vanishes with probability at least $1/(2Q)$.
The good eligible blocks of one term use disjoint sets of scalars, so these events are independent within the term.
Hence the term $a$ stays nonzero with probability at most
\[
\Bigl(1-\frac1{2Q}\Bigr)^{\lceil R\rceil}\le e^{-R/(2Q)} .
\]
No independence between different terms is needed: the expected number of terms that stay nonzero is at most $Ne^{-R/(2Q)}<1$.
So for some choice of the scalars every term vanishes, and the contraction of $F$ is zero.
This contradicts (b), because $F\langle J,u\rangle\neq0$.
\end{proof}

The scalars of part (c) are never computed.
Their existence is used only to show that a support of the smallest size is small.
The lemma and its proof use only that $F$ is a sum of at most $N$ partition products whose factor tables are not zero.
They remain valid when the factor tables have entries in $E$, and for any number of groups and any alphabet.

We come to the first theorem.
In it all blocks have size at most $h$, and we take $b=h$, so that every block is eligible.
We write $e_1,\dots,e_m$ for the standard coordinate vectors of $E^m$.

\begin{theorem}\label{app:PF:thm2}
Let $F$ be a sum of $N$ partition products on $d$ groups of alphabet $m\ge2$ over $\F_p$, with explicit factor tables and with all blocks of size at most $h$, and let $E$ be a finite extension of $\F_p$ with $Q\ge2h$ elements.
Put
\begin{equation}\label{eq:PF:support}
B_0=\lceil\log_2N\rceil+\lceil2d/Q\rceil,\qquad
R_0=2Q\bigl(\lceil\log_2(N+1)\rceil+1\bigr),\qquad
S=h\,(B_0+R_0).
\end{equation}
There is a deterministic algorithm which constructs vectors $v_i\in E^m$, one for each group, with the following property: if $F\neq0$, there is a nonzero contraction of $F$ with vectors
\[
x_1,\dots,x_d,\qquad x_i\in\{v_i,e_1,\dots,e_m\},
\]
in which all but at most $S$ groups use $v_i$.
The algorithm computes all these contractions, and on a nonzero input it returns a nonzero coefficient of $F$.
Its cost is at most
\begin{equation}\label{eq:PF:support-cost}
\poly(N,d,Q,m)\;m^{h}\sum_{j=0}^{\min(S,d)}\binom dj\,m^{j}
\end{equation}
operations, where the exponents of the polynomial are absolute constants.
For fixed $p$, and $Q$ polynomial in the other parameters, the arithmetic in $E$ and on the rational numbers of the algorithm has a polynomial bit overhead.
\end{theorem}

The base vectors need not make every factor nonzero.
The algorithm bounds the number of factors of each term that vanish at the base, for all terms at once.
For this reason a field of size $O_p(h)$ suffices, whatever the number $N$ of terms is.
There is no restriction on the number of distinct partitions.

\begin{proof}
We remove the zero terms and compute the vectors $v_i$ by \cref{app:PF:lem6} with $b=h$.
Every block is eligible, and every term has at most $B_0$ bad blocks.

Let $F\neq0$.
We apply \cref{app:PF:lem8} with $D_i=\{e_1,\dots,e_m\}$, which spans $E^m$.
Let $F\langle J,u\rangle\neq0$ with $J$ of the smallest size $s$.
The number $R_0$ satisfies
\[
Ne^{-R_0/(2Q)}=N\,e^{-\lceil\log_2(N+1)\rceil-1}\le\frac{N}{e\,(N+1)}<1 ,
\]
because $\log_2x\ge\ln x$ for $x\ge1$.
By \cref{app:PF:lem8}(c) there is a term $a$ such that fewer than $R_0$ good blocks of $\pi_a$ meet $J$.
The blocks of $\pi_a$ that meet $J$ cover $J$, and each has at most $h$ groups, so there are at least $s/h$ of them.
At most $B_0$ of them are bad.
Hence $s/h-B_0<R_0$, that is, $s<S$.
So a nonzero input has a nonzero contraction of the stated form whose support has fewer than $S$ groups.

The algorithm lists the sets $J$ of at most $\min(S,d)$ groups and, for each, all assignments of standard coordinate vectors to the groups of $J$.
There are $\sum_{j\le\min(S,d)}\binom djm^j$ such contractions.
Each is computed term by term: the contraction of a product is the product of the contractions of its factors, and the contraction of one factor table with its vectors costs at most $\poly(d,m)\,m^h$ operations.
With the cost of \cref{app:PF:lem6} this gives \eqref{eq:PF:support-cost}.
If all these contractions are zero, then $F=0$ by the preceding paragraph.

If one of them is nonzero, we obtain a coefficient by \cref{src:10.1:lem4}.
Each base vector $v_i$ that is still in use is a linear combination of standard coordinate vectors.
We replace it by one of them for which the contraction stays nonzero, trying at most $m$ candidates for each group and computing each candidate from the factor tables.
When all groups carry standard coordinate vectors, the contraction is a coefficient of $F$, and it is nonzero already over $\F_p$.
\end{proof}

The corollary evaluates the cost \eqref{eq:PF:support-cost}.
It separates the part of the exponent of $N$ that is a true dependence on the number of terms from an exponent of the alphabet written as a power of $N$.

\begin{corollary}\label{app:PF:cor2}
Fix $p$, and in \cref{app:PF:thm2} let $Q$ be the least power of $p$ that is at least $128h$.
\begin{enumerate}[label=(\roman*)]
\item For $h=o(d)$ and all sufficiently large $d$, the running time of the algorithm is at most
\begin{equation}\label{eq:PF:support-time}
\poly_p(d,N)\,(N+2)^{O_p(h^2\log(2m))}\,m^{d/2}.
\end{equation}
\item Consequently, whenever $h^2\log(2m)=o(d)$ the algorithm reaches the uniform target of \cref{src:10.1}: its time is $(N+2)^{o(d)}\poly_p(d)\,m^{(1-\epsilon)d}$ with $\epsilon=1/2$, for arbitrary numbers of terms and of distinct partitions.
For example, for $m$ polynomial in $d$ the block size may grow as $h=o(\sqrt{d/\log d})$.
\item There is a constant $c_p>0$ such that, if $h^2\log_2(N+1)\le c_pd$ and $h=o(d)$, the time is $\poly_p(N,d)\,m^{d/2}$ for all sufficiently large $d$, uniformly over $m\ge2$.
In this class the term exponent is an absolute constant for every alphabet.
The class contains polynomially many terms with $h=o(\sqrt{d/\log d})$.
\end{enumerate}
In particular, for a fixed block size $h$ the term exponent in (i) is $O_{p,h}(\log(2m))$, and by (iii) it is a constant as soon as $\log_2(N+1)\le c_pd/h^2$.
The dependence of the bounds on $p$ is not claimed to be uniform.
\end{corollary}

\begin{proof}
We have $128h\le Q<128ph$.
In $S=h(B_0+R_0)$ the only term that depends on $d$ is $h\lceil2d/Q\rceil\le2dh/Q+h\le d/64+h$, and the other terms are at most a constant times $hQ\log_2(N+2)$.
So
\begin{equation}\label{eq:PF:S-bound}
S\le\frac{d}{64}+C_p\,h^2\log_2(N+2)
\end{equation}
for a constant $C_p$ that depends only on $p$.

Let $z=1/(8m)$.
Since $z<1$, every summand with $j\le S$ is at most $z^{j-S}$ times itself, and therefore
\[
\sum_{j=0}^{\min(S,d)}\binom dj\,m^{j}\le z^{-S}(1+mz)^{d}=(8m)^{S}\,(9/8)^{d}.
\]
The estimate holds also if $S\ge d$; in that case the algorithm may list all coefficients, and the right side is still an upper bound.
Since $m\ge2$ we have $8m\le m^{4}$, and $(9/8)^{d}\le m^{d/4}$ because $(9/8)^4<2$.
With \eqref{eq:PF:S-bound} the number of contractions is at most
\begin{equation}\label{eq:PF:probe-count}
m^{4S+d/4}\le m^{5d/16}\,m^{4C_ph^2\log_2(N+2)}=m^{5d/16}\,(N+2)^{4C_ph^2\log_2m}.
\end{equation}
The preprocessing and the cost of one contraction add a factor $\poly(N,d,Q,m)\,m^{h}$.
Here $Q=O_p(h)$, and the remaining factor $m^{h+O(1)}$ is absorbed by the slack between $5d/16$ and $d/2$ when $h=o(d)$ and $d$ is large.
This proves (i), and (ii) follows, because under $h^2\log(2m)=o(d)$ the whole exponent of $N+2$ in \eqref{eq:PF:support-time} is $o(d)$.

For (iii) we use the first form of \eqref{eq:PF:probe-count}, before the exponent of $m$ is rewritten as an exponent of $N$.
The number of contractions is at most $m$ to the power
\[
\frac{5d}{16}+4C_p\,h^2\log_2(N+2).
\]
Since $\log_2(N+2)\le(\log_23)\log_2(N+1)$, a sufficiently small $c_p$ makes the second term at most $d/16$ under the hypothesis of (iii), and the slack between $6d/16$ and $d/2$ again absorbs $m^{h+O(1)}$.

The field $E$ is constructed within these bounds.
If $Q=p^{\kappa}$, we list the monic polynomials of degree $\kappa$ over $\F_p$ and divide each by all monic polynomials of degree at most $\lfloor\kappa/2\rfloor$.
A polynomial with no such divisor is irreducible, and an irreducible polynomial of degree $\kappa$ exists.
This costs a polynomial in $Q$, and the arithmetic in the quotient ring has a bit overhead polynomial in $\kappa$ for fixed $p$.
\end{proof}

These results put no condition on the number of distinct partitions, and they hold when every partition crosses every other.
They do not treat partitions with blocks whose size is comparable to $d$.
They decide zero and give a witness.
The argument shows that a witness of small support exists, and it gives no relation that expresses the other coefficients by the tested contractions, so it does not produce the quotient by $p$ of an integer input.

\subsubsection{Eligible blocks and cylinders}

We now let only a part of every term consist of small blocks.
Fix constants $0<\eta<1$ and $0<\delta<1$, which may be taken rational.
The maximum scope of the input is $h\le(1-\eta)d$.
An integer $b\ge1$ is given, which may grow with $d$, and we assume that in each supplied term the blocks of size at most $b$ cover at least $\delta d$ groups.
These eligible blocks may be entirely different in different terms, and their number need not be linear in $d$.
Nothing is assumed about the other blocks beyond the bound $h$, and no compatibility between the partitions is required.

\begin{theorem}\label{app:PF:eligible}
Under these hypotheses there is a deterministic zero test with witness, returning a nonzero coefficient of the original input, in time
\begin{equation}\label{eq:PF:eligible-time}
(N+2)^{O_{p,\delta}(b^2\log(2m))}\,\poly_{p,\eta,\delta}(d)\,m^{(1-\epsilon)d},\qquad\epsilon=\min(\eta/2,\delta/2),
\end{equation}
for all sufficiently large $d$.
In particular the term exponent is sublinear in $d$ whenever $b^2\log(2m)=o(d)$, even if $h$ grows linearly in $d$ and the partitions are arbitrarily many and cross arbitrarily.
Moreover, there is a constant $c_{p,\delta}>0$ such that under the condition
\begin{equation}\label{eq:PF:eligible-cond}
b^2\log_2(N+2)\le c_{p,\delta}\,d
\end{equation}
the time is $\poly_{p,\eta,\delta}(N,d)\,m^{(1-\epsilon)d}$ for all sufficiently large $d$, with a fixed polynomial dependence on $N$ and the same $\epsilon$.
Both bounds hold uniformly for every $m\ge2$, and they count bit operations.
\end{theorem}

For example, take $b=\lfloor d^{1/3}\rfloor$ and $m=d^{O(1)}$, and suppose that a fixed fraction of every term is covered by blocks of size at most $b$.
The other groups may lie in one or several factors of size of the order of $d$, subject only to $h\le(1-\eta)d$.
Then the term exponent in \eqref{eq:PF:eligible-time} is $O(d^{2/3}\log d)=o(d)$.
\Cref{app:PF:cor2} does not apply to such inputs, since it requires all scopes to be small.

For a fixed threshold $b$ the theorem reads as follows.

\begin{corollary}\label{app:PF:cor3}
Fix $p$, $\eta$, $\delta$ and an integer $b\ge1$.
For inputs with all scopes of size at most $(1-\eta)d$ in which the blocks of size at most $b$ cover at least $\delta d$ groups of every term, there is a deterministic zero test with witness in time
\[
(N+2)^{O_{p,\delta,b}(\log(2m))}\,\poly_{p,\eta,\delta}(d)\,m^{(1-\epsilon)d},\qquad\epsilon=\min(\eta/2,\delta/2),
\]
for all sufficiently large $d$, and in time $\poly_{p,\eta,\delta}(N,d)\,m^{(1-\epsilon)d}$ when $\log_2(N+2)\le c_{p,\delta}\,d/b^2$.
If all blocks have size at most $b$, the hypotheses hold for large $d$ with any fixed $\eta,\delta<1$.
\end{corollary}

\begin{proof}
This is \cref{app:PF:eligible} with $b$ fixed.
If all blocks have size at most $b$, they cover all $d$ groups, and $b\le(1-\eta)d$ once $d\ge b/(1-\eta)$.
\end{proof}

The proof of the theorem follows the proof of \cref{app:PF:thm2}, with three changes.
Firstly, the base vectors are chosen with regard to the eligible factors only, and the large factors are ignored at this step.
Secondly, a nonzero contraction of smallest support is no longer small.
Its support is instead contained in the union of the large blocks of one term, of the few bad eligible blocks of that term, and of few good eligible blocks.
We test all coefficients on such sets and do not list all small subsets of the $d$ groups, which would cost too much when only a small fraction of each term lies in eligible blocks and the alphabet is small.
Thirdly, the base vector of each group is completed to a basis.
All tables are transformed to these bases once, and every tested contraction is then read off the transformed tables, so the large tables are not contracted again for every test.

We fix the objects of the proof.
We remove the zero terms, and we may assume $b\le d$.
Let $E$ be the extension of $\F_p$ whose number of elements $Q$ is the least power of $p$ that is at least $16b/\delta$.
Then $Q\ge2b$ and $Q<16pb/\delta$, so $Q=O_{p,\delta}(b)$.
The field is constructed by trial division of monic polynomials, at a cost polynomial in $Q$, as in the proof of \cref{app:PF:cor2}.

The base consists of the nonzero vectors $v_1,\dots,v_d\in E^m$ of \cref{app:PF:lem6}.
Every term has at most $B_0=\lceil\log_2N\rceil+\lceil2d/Q\rceil$ bad eligible factors.
The eligible tables have at most $m^{\min(b,h)}$ entries, so the base is computed with $\poly(N,d,Q,m)\,m^{h}$ bit operations.
The factors that are not eligible are not read for it.

Next we make a common change of basis.
For every group $i$ choose a label $y_i$ with $v_i[y_i]\neq0$.
The vector $v_i$ and the standard coordinate vectors $e_y$ with $y\neq y_i$ form a basis of $E^m$.
We give $v_i$ the index $0$ and the other basis vectors the indices $1,\dots,m-1$.
For a tensor on a set of groups, its transformed coefficient at a tuple of indices is its contraction with the corresponding basis vectors.
We transform every supplied factor table into these bases, one group at a time.
On each fibre of length $m$ along the group $i$ we compute the one new entry, which is the contraction of the fibre with $v_i$, and we keep the $m-1$ entries at the labels $y\neq y_i$ in their new positions.
For a factor on a block $B$ this costs $O(\abs{B}\,m^{\abs{B}})$ operations in $E$.
The transformed tables have the sizes of the original ones.
We write $g_{a,B}$ for the transformed table of $f_{a,B}$ and $\widetilde F$ for the tensor of the transformed coefficients of $F$.
Since a contraction of a partition product is the product of the contractions of its factors,
\begin{equation}\label{eq:PF:transformed}
\widetilde F[\iota]=\sum_{a=1}^{N}\ \prod_{B\in\pi_a}g_{a,B}[\iota_B],\qquad\iota\in\{0,\dots,m-1\}^{d},
\end{equation}
so each transformed coefficient of $F$ is computed with $O(Nd)$ operations by looking up the tables.
The change of basis is invertible on every group, so $F=0$ if and only if $\widetilde F=0$.
The value of an eligible factor at the base is the entry of its transformed table at the index tuple $0$.

We call the set of groups $i$ with $\iota_i\neq0$ the support of the index tuple $\iota$.
For a set $T$ of groups, the cylinder over $T$ is the set of the index tuples whose support is contained in $T$.
It has $m^{\abs{T}}$ elements.
Put
\begin{equation}\label{eq:PF:R0-cyl}
R_0=\lceil2Q\log_2(2N)\rceil+1 ,
\end{equation}
and for a term $a$ let $U_a$ be the set of the groups that lie in blocks of $\pi_a$ which are not eligible or in bad eligible blocks of $\pi_a$.
The next lemma says where the support of a smallest witness lies.

\begin{lemma}\label{app:PF:lem9}
If $F\neq0$, let $\iota$ be an index tuple with $\widetilde F[\iota]\neq0$ whose support $J$ has the smallest possible size.
Then there is a term $a$ such that $J$ meets fewer than $R_0$ good eligible blocks of $\pi_a$.
Consequently $\iota$ lies in the cylinder over the union of $U_a$ and of at most $R_0$ good eligible blocks of $\pi_a$.
\end{lemma}

\begin{proof}
We apply \cref{app:PF:lem8} with $D_i=\{e_y:y\neq y_i\}$.
The contractions $F\langle J,u\rangle$ of that lemma are the transformed coefficients of $F$: the tuple $\iota$ with support $J$ corresponds to the choice of the basis vector with index $\iota_i$ as $u_i$ for $i\in J$.
The number $R_0$ satisfies $Ne^{-R_0/(2Q)}<Ne^{-\log_2(2N)}\le N/(2N)<1$, because $\log_2x\ge\ln x$ for $x\ge1$.
So \cref{app:PF:lem8}(c) gives a term $a$ such that fewer than $R_0$ good eligible blocks of $\pi_a$ meet $J$.
Every group of $J$ lies in a block of $\pi_a$.
This block is not eligible, or it is a bad eligible block, or it is one of the fewer than $R_0$ good eligible blocks that meet $J$.
\end{proof}

This statement is stronger than a bound on the size of $J$, and it is what keeps the number of tests small when the eligible blocks cover only a fraction of each term.

\begin{proof}[Proof of \cref{app:PF:eligible}]
The algorithm computes the field, the base, the transformed tables and, for each term $a$, the set $U_a$; the transformed tables tell the good eligible blocks from the bad ones.

\smallskip\noindent
Step 1: the test.
For each term $a$ the algorithm lists every set $\mathcal G$ of at most $R_0$ good eligible blocks of $\pi_a$.
For each it computes all transformed coefficients $\widetilde F[\iota]$ in the cylinder over $U_a\cup\bigcup\mathcal G$ by \eqref{eq:PF:transformed}.
If $F=0$, all of them are zero.
If $F\neq0$, one of them is nonzero by \cref{app:PF:lem9}.
The algorithm is correct without the hypothesis on the eligible mass, which is used only to bound the sizes of the cylinders.

\smallskip\noindent
Step 2: the number of tests.
We count the tested coefficients, with repetitions.
In the term $a$ the blocks that are not eligible cover at most $(1-\delta)d$ groups, and the bad eligible blocks cover at most $bB_0$ groups.
A good eligible block adds at most $b$ groups, and a partition has at most $d$ blocks, so there are at most $\binom dj$ sets $\mathcal G$ of $j$ blocks.
The number of tested coefficients is therefore at most
\begin{equation}\label{eq:PF:cyl-count}
N\,m^{(1-\delta)d+bB_0}\sum_{j=0}^{\min(R_0,d)}\binom dj\,m^{bj}.
\end{equation}
An implementation lists only sets of blocks of the partition, and not all subsets of the groups.

By the choice of $Q$ we have $2d/Q\le\delta d/(8b)$ and $Q=O_{p,\delta}(b)$, hence
\begin{equation}\label{eq:PF:cyl-param}
bB_0\le\frac{\delta d}{8}+b\log_2N+2b,\qquad bR_0=O_{p,\delta}\bigl(b^2\log(N+2)\bigr).
\end{equation}
For any $0<z<1$, multiplying each summand of the sum in \eqref{eq:PF:cyl-count} by $z^{j-R_0}\ge1$ bounds the sum by $z^{-R_0}(1+zm^{b})^{d}$.
We take $z=(\delta/16)\,m^{-b}$.
Since $m\ge2$,
\[
(1+\delta/16)^{d}\le m^{\delta d/8},\qquad z^{-R_0}=(16/\delta)^{R_0}\,m^{bR_0}\le m^{(b+\log_2(16/\delta))R_0}.
\]
Substituting this and \eqref{eq:PF:cyl-param} into \eqref{eq:PF:cyl-count} shows that at most
\begin{equation}\label{eq:PF:cyl-bound}
N\,m^{(1-3\delta/4)d+C\,b^2\log_2(N+2)}
\end{equation}
coefficients are tested, with a constant $C$ that depends only on $p$ and $\delta$.
The bound holds for every $m\ge2$, also for $m=2$.
It may exceed the number $m^d$ of all coefficients, in which case one lists all coefficients.

\smallskip\noindent
Step 3: the witness.
Suppose that $\widetilde F[\iota]\neq0$ has been found.
This is a nonzero contraction of $F$ with a rank-one probe, which consists of the basis vectors with the indices $\iota_i$.
By \cref{src:10.1:lem4} we replace each basis vector in turn by a standard coordinate vector for which the contraction stays nonzero.
One of the $m$ candidates works, by linearity.
Each candidate is evaluated as a sum of products of contractions of the original factor tables, at a cost of $\poly(N,d,Q,m)\,m^{h}$.
The tuple of labels that results is a coordinate of the original input, and the coefficient there is nonzero already over $\F_p$.

\smallskip\noindent
Step 4: the running time.
Reading the tables, computing the base, transforming the tables and extracting the witness cost $\poly(N,d,Q,m)\,m^{h}$ together.
This cost is additive: it is not multiplied by the number \eqref{eq:PF:cyl-bound} of tested coefficients.
Listing the index tuples of Step 1 and evaluating the coefficients costs \eqref{eq:PF:cyl-bound} times a polynomial in $N$, $d$, $\log Q$ and $m$.
Since $b\le d$, the factors that depend on $Q$ are polynomial in $d$.
The fixed powers $m^{O(1)}$ are absorbed for large $d$: we have $m^{h+O(1)}\le m^{(1-\eta/2)d}$ because $h\le(1-\eta)d$, and $m^{(1-3\delta/4)d+O(1)}\le m^{(1-5\delta/8)d}$.
Finally
\[
m^{C\,b^2\log_2(N+2)}=(N+2)^{C\,b^2\log_2m},
\]
and the polynomial in $N$ is absorbed in this power, since $b^2\log_2(2m)\ge1$.
This proves \eqref{eq:PF:eligible-time}.

For the second bound we do not rewrite the power of $m$.
Choose $c_{p,\delta}$ so small that \eqref{eq:PF:eligible-cond} implies $C\,b^2\log_2(N+2)\le\delta d/8$.
Then \eqref{eq:PF:cyl-bound} is at most $N\,m^{(1-5\delta/8)d}$, and for large $d$ the total time is at most a polynomial in $N$ and $d$ times $m^{(1-\epsilon)d}$, where the fixed powers of $m$ are absorbed in the slack between $5\delta/8$ and $\delta/2$.
\end{proof}

The theorem does not cover inputs in which all factors are large.
A list of bipartitions of the groups into two halves has no eligible blocks when $b<d/2$.
Like \cref{app:PF:thm2}, the theorem is a zero test with witness over a field.
The argument with the smallest support does not reconstruct the coefficients from the tested ones, so it does not give the quotient by $p$ of an integer input.

\subsubsection{An explicit hitting family on chunks}

The tests of \cref{app:PF:thm2,app:PF:eligible} read the factor tables when they choose their base vectors.
The next result constructs a family of probes without reading any table, for tensors on a logarithmic number of binary groups.
This is the situation of the contraction schedules of \cref{sec:src:10.1,sec:src:10.2}, where a family of probes is applied to the coordinates of one stage and must hit the slices of all residual tensors on these coordinates.
Such a slice is a sum of at most $N$ partition products along the partitions that the supplied partitions induce on the stage.
The induced partitions are determined by the supplied partitions and by the stage, and they do not depend on the factor tables or on earlier contractions.
So a family for a stage may be constructed from the list of these partitions.
The proposition does this in time polynomial in $N$ when, in every partition of the list, the blocks of size at most $b$ cover a fixed fraction of the coordinates.
The field of the probes is a fixed finite field, which depends neither on $N$ nor on the number of coordinates.
The method is that of \cref{app:PF:eligible}.
Since no table may be read, no single base can be selected, and the family uses all bases of an explicit list that is guaranteed to contain a suitable one for every tensor.

We write $H_2(x)=-x\log_2x-(1-x)\log_2(1-x)$ for the binary entropy.

\begin{proposition}\label{app:PF:prop1}
Fix $p$, an integer $b\ge1$ and a rational number $0<\delta<1$.
There are a finite extension $E$ of $\F_p$ and a constant $C$, both depending only on $p$, $b$ and $\delta$, with the following property.
Let $C'\ge C$ be a fixed constant, and let $N\ge1$ and $n$ be integers with
\[
C\log_2(N+2)\le n\le C'\log_2(N+2).
\]
Let a list of at most $N$ partitions of $n$ binary groups be given, and assume that in every partition of the list the blocks of size at most $b$ cover at least $\delta n$ groups.
The other blocks are arbitrary.
Then one can compute deterministically, in time polynomial in $N$ with constants depending on $p$, $b$, $\delta$ and $C'$, a family of at most
\[
2^{(1-\delta/4)n}
\]
rank-one probes over $E$ that hits every nonzero tensor on the $n$ groups which is a sum of at most $N$ partition products, each along a partition of the list, with arbitrary factor entries in $E$.
The computation reads no factor table.
The family depends only on the list of partitions, and it can be computed once and used for all tensors with this list.
\end{proposition}

The bound on the size of the blocks that carry the mass is essential for the proof.
The proposition says nothing about lists of balanced bipartitions.

\begin{proof}
We call a block eligible if its size is at most $b$.

\smallskip\noindent
Step 1: constants.
Choose a rational number $\theta>0$ with $2\theta<1/2$ and
\begin{equation}\label{eq:PF:gen-theta}
H_2(2\theta)+2b\theta<\delta/4 .
\end{equation}
Let $E$ be an extension of $\F_p$ with $Q\ge\max(2b,8b/\theta)$ elements.
Choose a rational number $\alpha$ with $0<\alpha<\theta/4$ and $b\alpha<1/2$, so small that
\begin{equation}\label{eq:PF:gen-alpha}
H_2(b\alpha)+b\alpha\log_2Q\le\delta/4 .
\end{equation}
Put $t=\lfloor\alpha n\rfloor$, $u=bt$ and $w=\lceil\theta n\rceil$.
The constant $C$ is taken so large that $t\ge1$ and that the three further conditions hold which are stated where they are used: \eqref{eq:PF:gen-union}, \eqref{eq:PF:gen-blocks} and $N\le2^{\delta n/4}$.
All these constants depend only on $p$, $b$ and $\delta$.

\smallskip\noindent
Step 2: a list of bases with limited independence.
Let $\kappa$ be the least integer with
\begin{equation}\label{eq:PF:gen-kappa}
Q^{\kappa}>\sum_{j=0}^{u-1}\binom njQ^{j}.
\end{equation}
We construct vectors $g_1,\dots,g_n\in E^{\kappa}$ one after the other, taking each outside the span of every set of at most $u-1$ of the earlier vectors.
The union of these spans has at most $\sum_{j<u}\binom njQ^j$ elements, so by \eqref{eq:PF:gen-kappa} a choice exists, and it is found by listing $E^{\kappa}$.
Every set of at most $u$ of the vectors $g_i$ is linearly independent.
Otherwise take a dependent set of at most $u$ vectors that is minimal, and the vector of largest index in it; this vector lies in the span of at most $u-1$ earlier vectors, which was excluded.

For $z\in E^{\kappa}$ put
\[
v(z)=\bigl(\langle g_1,z\rangle,\dots,\langle g_n,z\rangle\bigr)\in E^{n}.
\]
We call $v(z)$ a base, and the list of all $v(z)$, with possible repetitions, has $Q^{\kappa}$ members.
For a uniformly random $z$ the entries of $v(z)$ on any set $I$ of at most $u$ coordinates are independent and uniform in $E$, because the linear map $z\mapsto(\langle g_i,z\rangle)_{i\in I}$ is onto $E^{I}$.

We bound $Q^{\kappa}$.
For $0<\lambda\le1/2$ and $j\le\lambda n$ we have $\lambda^{j}(1-\lambda)^{n-j}\ge\lambda^{\lambda n}(1-\lambda)^{(1-\lambda)n}=2^{-nH_2(\lambda)}$, so the binomial expansion of $(\lambda+(1-\lambda))^{n}=1$ gives
\begin{equation}\label{eq:PF:entropy}
\sum_{j\le\lambda n}\binom nj\le2^{nH_2(\lambda)} .
\end{equation}
By the minimality of $\kappa$ and by \eqref{eq:PF:entropy} with $\lambda=b\alpha\ge u/n$,
\[
Q^{\kappa}\le Q\sum_{j=0}^{u-1}\binom njQ^{j}\le Q^{u}\,2^{nH_2(b\alpha)},
\]
and \eqref{eq:PF:gen-alpha} gives $\log_2Q^{\kappa}\le\delta n/4$.
The number of bases is at most $2^{\delta n/4}$.
Listing $E^{\kappa}$ and the at most $2^{n}$ sets of earlier vectors, and testing membership in a span by elimination, takes time polynomial in $N$, because $n\le C'\log_2(N+2)$ and $Q$ is fixed.

On a group $i$ of alphabet $2$ a base $v$ determines the vector $(1,v_i)\in E^{2}$, which we call the base vector of the group.

\smallskip\noindent
Step 3: for every tensor, one base of the list has few bad blocks in every term.
This step and the next are part of the proof only; the construction does not carry them out.
Fix a nonzero tensor $T$ of the class and discard its zero terms.
The value of an eligible factor $f$ on a block $B$ at a base $v$ is
\[
\sum_{x\in\{0,1\}^{B}}f[x]\prod_{i\in B}v_i^{x_i} .
\]
It is a polynomial in the entries $v_i$, $i\in B$, of degree at most one in each of them, and it is not the zero polynomial because $f\neq0$.
By the bound on the roots of a polynomial of total degree at most $b$, used as in the proof of \cref{src:10.1:lem2}, it vanishes with probability at most $b/Q$ when these entries are independent and uniform.
We call an eligible block of a term bad at $v$ if the value of its factor is zero, and good otherwise.

Take $z$ uniformly at random.
For $t$ disjoint eligible blocks the union has at most $bt=u$ coordinates, so the entries of $v(z)$ on it are independent and uniform, and the probability that all $t$ blocks are bad is at most $(b/Q)^{t}$.
Consider one term.
Its partition has at most $n$ blocks, so the expected number of sets of $t$ of its eligible blocks that are all bad is at most $\binom nt(b/Q)^{t}$.
If the term has at least $w$ bad blocks, there are at least $\binom wt$ such sets.
By the Markov inequality,
\[
\Pr\bigl[\text{the term has at least $w$ bad blocks}\bigr]\le\frac{\binom nt}{\binom wt}\Bigl(\frac bQ\Bigr)^{t}\le\Bigl(\frac{2b}{\theta Q}\Bigr)^{t}\le4^{-t}.
\]
The second inequality holds because $\binom nt/\binom wt=\prod_{i<t}(n-i)/(w-i)\le(n/(w-t))^{t}$ and $t\le\alpha n<\theta n/4\le w/2$, so that $w-t\ge w/2\ge\theta n/2$.
The third holds because $Q\ge8b/\theta$.
We require of $C$ that
\begin{equation}\label{eq:PF:gen-union}
N\,4^{-t}<1 ,
\end{equation}
which holds for $n\ge C\log_2(N+2)$ with $C$ large, since $t\ge\alpha n-1$.
By the union bound over the at most $N$ terms, there is a $z$ such that at the base $v(z)$ every term of $T$ has fewer than $w$ bad eligible blocks.

\smallskip\noindent
Step 4: where a smallest witness lies.
Fix such a base $v=v(z)$.
On every group use the basis of $E^{2}$ that consists of the base vector $(1,v_i)$, with index $0$, and the vector $(0,1)$, with index $1$.
As in the proof of \cref{app:PF:eligible}, the transformed coefficient of $T$ at an index tuple $\iota\in\{0,1\}^{n}$ is the contraction of $T$ with the corresponding basis vectors, and the support of $\iota$ is the set of the groups with $\iota_i=1$.
Since $T\neq0$, some transformed coefficient is nonzero; let $\iota$ be one whose support $J$ is as small as possible.
We apply \cref{app:PF:lem8} to $T$, with the base vectors $(1,v_i)$, with $D_i=\{(0,1)\}$ and with
\[
R_0=\lceil2Q\ln(2N+2)\rceil+1,\qquad Ne^{-R_0/(2Q)}\le\frac{N}{2N+2}<1 .
\]
The lemma applies because $Q\ge2b$.
It gives a term $a$ such that $J$ meets fewer than $R_0$ good eligible blocks of the partition $\pi$ of this term.
By Step~3 it meets fewer than $w$ bad ones.
We require of $C$ that
\begin{equation}\label{eq:PF:gen-blocks}
w+R_0\le2\theta n ,
\end{equation}
which holds for $n\ge C\log_2(N+2)$ with $C$ large, since $w\le\theta n+1$ and $R_0=O_Q(\log(N+2))$.
This condition does not involve the factor entries.
So $J$ is contained in the union of the blocks of $\pi$ that are not eligible and of at most $\lfloor2\theta n\rfloor$ eligible blocks of $\pi$.

\smallskip\noindent
Step 5: the family.
The family is indexed by a base $v(z)$, $z\in E^{\kappa}$, a partition $\pi$ of the list, a set $\mathcal G$ of at most $\lfloor2\theta n\rfloor$ eligible blocks of $\pi$, and an index tuple $\iota\in\{0,1\}^{n}$ whose support lies in the union of $\bigcup\mathcal G$ and of the blocks of $\pi$ that are not eligible.
The probe with this index has the vector $(0,1)$ on the groups of the support of $\iota$ and the base vector $(1,v_i(z))$ on all other groups.
It is a rank-one probe, and its contraction with a tensor is the transformed coefficient of the tensor at $\iota$ for the base $v(z)$.
By Steps 3 and 4 the family hits every nonzero tensor of the class.

For one base and one partition, the blocks that are not eligible cover at most $(1-\delta)n$ groups, there are at most $\binom nj$ sets of $j$ eligible blocks, and each eligible block has at most $b$ groups.
By \eqref{eq:PF:entropy} with $\lambda=2\theta$ and by \eqref{eq:PF:gen-theta} the number of probes for one base and one partition is at most
\[
2^{(1-\delta)n}\sum_{j\le2\theta n}\binom nj\,2^{bj}\le2^{(1-\delta)n+nH_2(2\theta)+2b\theta n}<2^{(1-3\delta/4)n}.
\]
There are at most $2^{\delta n/4}$ bases, and at most $N\le2^{\delta n/4}$ partitions once $C\ge4/\delta$.
So the family has at most $2^{(1-\delta/4)n}$ probes.
All steps of the construction, including the writing of the output, take time polynomial in $2^{n}Q^{\kappa}N$, which is polynomial in $N$.
\end{proof}

\begin{remark}\label{app:PF:rem1}
\Cref{app:PF:prop1} is a statement about hitting families, and it is not by itself a zero test for inputs with small-scope mass.
It is a solution, for lists of partitions with small-scope mass at a fixed threshold, of a variant of the binary generator problem of \cref{src:10.2:prob1} in which the generator is given the list of partitions, the field is fixed, and the bound on the scopes is replaced by the hypothesis on the mass.
When the degree is small compared with $\log N$, a stage of the schedule of \cref{src:10.2:lem2} contains several bits of every group.
A block of $b$ groups then becomes a scope of $ab$ coordinates of the stage, where the number $a$ of bits grows with $N$, and the hypothesis of a bounded block size is lost.
For this reason the zero test for a fixed threshold that holds at all degrees is obtained in a different way, through a fractional cut, in \cref{app:PF:prop2,loc:S15b:fixed-threshold}.
\end{remark}

\subsubsection{A common fractional cut for a fixed threshold}

For a fixed threshold $b$ the dependence on $N$ can be made polynomial for every alphabet.
The reason is that small-scope mass at a bounded threshold gives all partitions of the input a common fractional margin in the sense of \cref{src:10.4:def1}, under one explicit vector of weights.
The vector is known, so the third part of \cref{src:10.4:thm1} applies.
A fractional cut survives the replication of a group into several bits, which a bound on the block size does not, and this is why the route works at all degrees.
\Cref{loc:S15b:fixed-threshold} proves a statement of this kind with another weight vector.
Here we give the form in which the bound on the scopes is not a separate hypothesis but follows from the mass of the small blocks.

\begin{proposition}\label{app:PF:prop2}
Fix $p$, an integer $b\ge1$ and a constant $0<\delta\le1$.
Let $F$ be a sum of $N$ explicit partition products over $\F_p$ on $d$ groups of alphabet $m\ge2$, and assume that in every one of its partitions the blocks of size at most $b$ cover at least $\delta d$ groups.
\begin{enumerate}[label=(\alph*)]
\item Let $d\ge2b(b+1)$, put $n_+=\lfloor d/(b+1)\rfloor$ and $\rho=n_+/d$, and let $w$ be the vector with the entry $(1-\rho)/2$ on any $n_+$ groups and the entry $-\rho/2$ on all others.
Then $w\in[-1/2,1/2]^d$, $\sum_iw_i=0$, and
\begin{equation}\label{eq:PF:block-weight}
\Bigl\lvert\sum_{i\in B}w_i\Bigr\rvert\ge\frac{1}{4(b+1)}\qquad\text{for every set $B$ of groups with $1\le\abs{B}\le b$.}
\end{equation}
Consequently every partition $\pi$ of the input has the margin
\begin{equation}\label{eq:PF:mass-margin}
D_\pi(w)=\sum_{B\in\pi}\Bigl\lvert\sum_{i\in B}w_i\Bigr\rvert\ge\frac{\delta d}{4b(b+1)} .
\end{equation}
\item Every block of the input with more than $b$ groups has at most $(1-\delta)d$ groups, and for $d\ge2b$ all blocks have at most $(1-\delta/2)d$ groups.
\item For all sufficiently large $d$ there is a deterministic zero test with witness, returning a coefficient of the original input, in time
\[
\poly_{p,b,\delta}(N,d,\log(2m))\,m^{(1-\xi)d},
\]
with a fixed $\xi>0$ that depends only on $p$, $b$ and $\delta$.
The term exponent is a constant that depends neither on the alphabet nor on the degree.
\end{enumerate}
\end{proposition}

\begin{proof}
For (a), the sum of the entries is $n_+(1-\rho)/2-(d-n_+)\rho/2=(n_+-d\rho)/2=0$, and $0<\rho\le1$ gives $w\in[-1/2,1/2]^d$.
Let $B$ have $s$ groups, $1\le s\le b$, of which $k$ have the positive weight.
Then
\[
\sum_{i\in B}w_i=\frac{k(1-\rho)-(s-k)\rho}{2}=\frac{k-s\rho}{2}.
\]
Since $1\le s\le b$, the number $s/(b+1)$ is not an integer, and its distance from every integer is at least $1/(b+1)$.
From $d/(b+1)-1<n_+\le d/(b+1)$ we get $0\le1/(b+1)-\rho<1/d$, so $s\rho$ differs from $s/(b+1)$ by less than $s/d\le b/d$.
Hence
\[
\abs{k-s\rho}\ge\frac{1}{b+1}-\frac bd\ge\frac{1}{2(b+1)},
\]
where the last step uses $d\ge2b(b+1)$.
This proves \eqref{eq:PF:block-weight}.
In a partition of the input the blocks of size at most $b$ cover at least $\delta d$ groups, so there are at least $\delta d/b$ of them, and \eqref{eq:PF:mass-margin} follows.
The vector is explicit, and it does not depend on the number or on the position of the small blocks.

For (b), a block with more than $b$ groups is disjoint from the blocks of size at most $b$ of its partition, which cover at least $\delta d$ groups.
A block with at most $b$ groups has at most $b\le d/2\le(1-\delta/2)d$ groups when $d\ge2b$.

For (c), let $d\ge2b(b+1)$.
Fix rational numbers $0<\eta\le\delta/2$ with $\eta<1$ and $0<\gamma\le\delta/(4b(b+1))$; then $\gamma<1/2$.
By (b) all scopes have size at most $(1-\eta)d$, and by (a) the vector $w$ has sum zero and gives every partition of the input a margin of at least $\gamma d$.
Its entries are rational with denominator $2d$.
We supply $w$ to the algorithm of \cref{src:10.4:thm1}(iii).
That algorithm rounds the vector to a constant denominator by \cref{src:10.4:lem1}, which keeps a fixed part of the margin, and it is a deterministic zero test with witness.
By \cref{src:10.4:thm1}(iii) its time has the form \eqref{eq:S15a:margin-time} with the factor $(N+2)^{O(\log(2d))}$ replaced by a fixed power of $N+2$, for every $m$.
All its constants depend only on $p$, $\eta$ and $\gamma$, and these depend only on $p$, $b$ and $\delta$.
\end{proof}

\subsubsection{The prefix method}

The last result of this appendix is of a different kind.
It holds over every field, it counts field operations, and it uses fast matrix multiplication.
The input is written as a product of matrices along an order of its coordinates.
The algorithm reads a prefix of the coordinates and keeps, for the prefix tuples, a basis of the row vectors that this product reaches.
It then evaluates the input only at the prefix tuples of the basis, combined with all tuples on the remaining coordinates.
This saves a fixed fraction of the exponent if two conditions hold for every supplied partition at once.
The row space at the prefix must be smaller, by a factor $m^{\gamma d}$, than the number of prefix tuples, and the prefix must be short enough for the propagation of the basis, whose cost is a power $\omega$ of the width.
For the first condition the prefix reads a few groups completely and a fraction of the bits of all other groups.
A block that contains a completely read group is then more than half read, so its table has rank less than the number of its read tuples.
The two conditions can be met together when $(h-2)/(2(h-1))<1/\omega$.

Let $\Bbbk$ be an arbitrary field.
In this part $F=\sum_{a=1}^{N}\prod_{B\in\pi_a}f_{a,B}$ is a sum of $N$ partition products on $d$ groups of alphabet $m$ with explicit factor tables over $\Bbbk$, and all blocks have size at most $h$.
There is no restriction on the number $K$ of distinct partitions.
An exponent of square matrix multiplication over $\Bbbk$ is a real number $\omega>2$ such that two square matrices of side $n$ over $\Bbbk$ can be multiplied with $O(n^{\omega})$ operations in $\Bbbk$.
The exponent $\log_27$ of Strassen \cite{Str69} is one over every field.

\begin{theorem}\label{app:PF:thm3}
Fix an integer $h\ge2$ and an exponent $\omega>2$ of square matrix multiplication over $\Bbbk$ such that
\begin{equation}\label{eq:PF:theta}
\theta_h:=\frac{h-2}{2(h-1)}<\frac1\omega .
\end{equation}
For arbitrary families of partitions with all blocks of size at most $h$ there is a deterministic zero test, which returns a nonzero coefficient on rejection, with
\[
N^{O(1)}\,\poly(d,\log(2m))\,m^{(1-\epsilon)d}
\]
operations in $\Bbbk$, for some constant $\epsilon>0$, all sufficiently large $d$ and all $m\ge1$.
The constants depend only on $h$ and $\omega$.
In particular $h=4$ is allowed with the exponent $\omega=\log_27$ of Strassen, and $h=7$ is allowed with any exponent of square matrix multiplication that is strictly below $12/5$.
\end{theorem}

\begin{remark}\label{app:PF:rem2}
The condition \eqref{eq:PF:theta} is the exponent condition to which \cref{tab:S15a:regimes} refers.
For $h=2,3,4,5,6,7$ the number $\theta_h$ is $0$, $1/4$, $1/3$, $3/8$, $2/5$, $5/12$, so the condition reads $\omega<4$ for $h=3$, then $\omega<3$, $\omega<8/3$, $\omega<5/2$ and $\omega<12/5$ for $h=4,5,6,7$, and it is empty for $h=2$.
The exponent of Strassen satisfies it for $h\le4$.
The theorem takes the exponent as given, and it uses the multiplication algorithm only through its number of operations.
Since $\theta_h$ increases to $1/2$, every fixed $\omega>2$ allows only block sizes up to a bound.
\end{remark}

The proof needs four lemmas on matrix products along an order of coordinates.
By elementary coordinates we mean either the $d$ groups, each of alphabet $m$, or the bits of the groups after the alphabet has been padded to a power of two.
We fix an order $z_1,\dots,z_\ell$ of the elementary coordinates.
A prefix tuple of length $j$ is a tuple of labels of $z_1,\dots,z_j$, and a suffix tuple is a tuple of labels of the remaining coordinates.
The elementary coordinates of a block $B$ are those of its groups, and they inherit an order.
The flattening of a table across a set of its coordinates is the matrix whose rows are indexed by the tuples on this set and whose columns are indexed by the tuples on the other coordinates of the table.

The first lemma writes one table as a product of matrices.
Such a product is called a tensor train, and the matrices are its cores.

\begin{lemma}\label{app:PF:lem10}
Let $A\neq0$ be a table over $\Bbbk$ on coordinates $y_1,\dots,y_s$ with $D$ entries.
For $0\le j\le s$ let $r_j$ be the rank of the flattening of $A$ across $\{y_1,\dots,y_j\}$, so that $r_0=r_s=1$.
There are matrices $H_j(x)\in\Bbbk^{r_{j-1}\times r_j}$, one for each $1\le j\le s$ and each label $x$ of $y_j$, with
\begin{equation}\label{eq:PF:train}
A[x_1,\dots,x_s]=H_1(x_1)\,H_2(x_2)\cdots H_s(x_s)
\end{equation}
for all tuples of labels.
They are computed with $O(sD^{3/2})$ operations.
Each $r_j$ is at most the number of tuples on $y_1,\dots,y_j$ and at most the number of tuples on $y_{j+1},\dots,y_s$.
\end{lemma}

\begin{proof}
Let $A_j$ be the flattening of $A$ across $\{y_1,\dots,y_j\}$; its rank is $r_j$, and the last claim of the lemma is the bound of a rank by the numbers of rows and columns.
We construct the cores for $j=1,\dots,s$ together with a matrix $R_j$ that has $r_j$ rows and one column for each tuple on $y_{j+1},\dots,y_s$.
Let $P_j$ be the matrix with one row for each tuple $(x_1,\dots,x_j)$, namely the row vector $H_1(x_1)\cdots H_j(x_j)$ of length $r_j$.
The construction maintains
\begin{equation}\label{eq:PF:train-inv}
A_j=P_jR_j\qquad\text{and}\qquad\rank P_j=r_j ,
\end{equation}
so that $P_j$ has independent columns.
For $j=0$ let $P_0$ be the matrix $(1)$ and let $R_0$ be $A$ written as one row.

Let $j\ge1$.
Reshape $R_{j-1}$ into the matrix $R'_{j-1}$ whose rows are indexed by the pairs $(\beta,x_j)$ of a row index $\beta$ of $R_{j-1}$ and a label of $y_j$, and whose columns are indexed by the tuples on $y_{j+1},\dots,y_s$.
Then $A_j=(P_{j-1}\otimes I)\,R'_{j-1}$, where $I$ is the identity matrix on the labels of $y_j$.
The matrix $P_{j-1}\otimes I$ has independent columns, so $R'_{j-1}$ has the rank $r_j$ of $A_j$.
By elimination we factor $R'_{j-1}=L_jR_j$, where $R_j$ consists of $r_j$ independent rows of $R'_{j-1}$ and $L_j$ has $r_j$ independent columns.
Let $H_j(x)$ be the matrix with the entries $L_j[(\beta,x),\beta']$.
Then $P_j=(P_{j-1}\otimes I)L_j$ has independent columns and $A_j=P_jR_j$, which is \eqref{eq:PF:train-inv}.
For $j=s$ the matrix $R_s$ is a nonzero scalar, and we multiply the cores $H_s(x)$ by it; then \eqref{eq:PF:train-inv} is \eqref{eq:PF:train}.

The matrix $R'_{j-1}$ has $r_{j-1}$ times as many entries as there are tuples on $y_j,\dots,y_s$, and $r_{j-1}$ is at most the number of tuples on $y_1,\dots,y_{j-1}$.
So it has at most $D$ entries.
A matrix with $u$ rows, $v$ columns and $uv\le D$ is factored by elimination with $O(uv\min(u,v))\le O(D^{3/2})$ operations.
\end{proof}

The second lemma combines the trains of the factors into one train for $F$.

\begin{lemma}\label{app:PF:lem11}
Assume that no factor table of $F$ is zero.
For a term $a$ and $0\le j\le\ell$ let
\[
w_{a,j}=\prod_{B\in\pi_a}r_{a,B,j},\qquad w_j=\sum_{a=1}^{N}w_{a,j},
\]
where $r_{a,B,j}$ is the rank of the flattening of $f_{a,B}$ across those of its coordinates that are among $z_1,\dots,z_j$.
There are a row vector $\varphi_0$ of length $w_0=N$, matrices $M_j(x)\in\Bbbk^{w_{j-1}\times w_j}$ for $1\le j\le\ell$ and every label $x$ of $z_j$, and a column vector $\varphi_1$ of length $w_\ell=N$, such that
\begin{equation}\label{eq:PF:big-train}
F[x_1,\dots,x_\ell]=\varphi_0\,M_1(x_1)\cdots M_\ell(x_\ell)\,\varphi_1
\end{equation}
for all tuples of labels.
The number $w_{a,j}$ is at most the product, over the blocks $B$ of $\pi_a$, of the smaller of two numbers: the number of tuples on the coordinates of $B$ among $z_1,\dots,z_j$, and the number of tuples on its other coordinates.
In particular $w_{a,j}$ is at most the number of prefix tuples of length $j$.
\end{lemma}

\begin{proof}
For every factor $f_{a,B}$ take the cores $H^{a,B}$ of \cref{app:PF:lem10} along the inherited order of its coordinates.
For the term $a$ and the position $j$, let $B_0$ be the block of $\pi_a$ to which $z_j$ belongs.
Put
\[
M_{a,j}(x)=H^{a,B_0}(x)\otimes\bigotimes_{B\in\pi_a,\ B\neq B_0}I_{r_{a,B,j}},
\]
where $H^{a,B_0}(x)$ is the core of $f_{a,B_0}$ at the coordinate $z_j$ and $I_r$ is the identity matrix of side $r$.
The ranks of the blocks $B\neq B_0$ do not change from $j-1$ to $j$, so $M_{a,j}(x)$ has $w_{a,j-1}$ rows and $w_{a,j}$ columns.
A product of Kronecker products is the Kronecker product of the products.
So $M_{a,1}(x_1)\cdots M_{a,\ell}(x_\ell)$ is the Kronecker product over $B\in\pi_a$ of the products of the cores of $f_{a,B}$, which by \eqref{eq:PF:train} is the scalar $\prod_Bf_{a,B}[x_B]$.
Let $M_j(x)$ be the block diagonal matrix with the blocks $M_{a,j}(x)$, $a=1,\dots,N$, and let $\varphi_0$ and $\varphi_1$ have all entries equal to $1$.
Then \eqref{eq:PF:big-train} is the sum of the terms.
The bounds on $w_{a,j}$ follow from the last claim of \cref{app:PF:lem10}.
\end{proof}

The third lemma is a reduction of a matrix to a basis of its rows which keeps track of the rows of the given matrix.

\begin{lemma}\label{app:PF:lem12}
Let $\omega>2$ be an exponent of square matrix multiplication over $\Bbbk$.
For a matrix $X$ over $\Bbbk$ with $\mu$ rows and $\nu$ columns one can compute, with $O((\mu+\nu)\mu^{\omega-1})$ operations, a set $I$ of row indices such that the rows of $X$ with index in $I$ form a basis of the row space of $X$.
\end{lemma}

\begin{proof}
We describe a recursive procedure.
On a matrix $X$ it returns a set $I$ of row indices, a set $P$ of column indices with $\abs{P}=\abs{I}$, and a matrix $Y$ with $\abs{I}$ rows whose rows span the row space of $X$ and whose columns with index in $P$ form an identity matrix.

If $X$ has one row, the procedure returns empty sets when the row is zero.
Otherwise $I$ consists of this row, $P$ of one column in which the row has a nonzero entry, and $Y$ is the row divided by this entry.

If $X$ has more than one row, split it into an upper half $X'$ and a lower half $X''$.
Apply the procedure to $X'$, with result $(I',P',Y')$.
Let $Z=X''-X''_{P'}\,Y'$, where $X''_{P'}$ is the matrix of the columns of $X''$ with index in $P'$.
The rows of $Z$ vanish in the columns of $P'$, and every row of $Z$ differs from the corresponding row of $X''$ by an element of the row space of $X'$.
Apply the procedure to $Z$, with result $(I'',P'',Y'')$; then $P''$ is disjoint from $P'$.
Return $I=I'\cup I''$, where the indices of $I''$ refer to rows of $X''$, then $P=P'\cup P''$, and the matrix $Y$ with the rows of $Y'-Y'_{P''}Y''$ followed by the rows of $Y''$.

We check the result.
The row space of $X$ is the sum of the row spaces of $X'$ and of $Z$.
A nonzero vector of the row space of $X'$, which is that of $Y'$, has a nonzero entry in a column of $P'$, and the vectors of the row space of $Z$ vanish there.
So the sum is direct, of dimension $\abs{I'}+\abs{I''}$.
The rows of $X$ with index in $I'$ span the row space of $X'$.
Modulo this space the rows of $X$ with index in $I''$ are the corresponding rows of $Z$, which span the row space of $Z$.
So the rows with index in $I$ span the row space of $X$, and their number is its dimension.
The rows of $Y$ span the same space.
In the columns of $P'$ the matrix $Y''$ vanishes and $Y'$ is the identity, and in the columns of $P''$ the matrix $Y'-Y'_{P''}Y''$ vanishes and $Y''$ is the identity.

For the cost, the two products at a call with $\mu$ rows multiply a matrix with at most $\mu/2+1$ rows and columns by a matrix with $\nu$ columns.
Cutting the columns into pieces of that length reduces each product to $O(\nu/\mu+1)$ products of square matrices, at a cost of $O((\mu+\nu)\mu^{\omega-1})$.
At depth $i$ of the recursion there are $2^{i}$ calls with about $\mu/2^{i}$ rows, of total cost $O\bigl((\mu\,2^{-i(\omega-1)}+\nu\,2^{-i(\omega-2)})\,\mu^{\omega-1}\bigr)$.
The sum over $i$ is a geometric series because $\omega>2$.
\end{proof}

The fourth lemma is the test.
For a prefix tuple $u=(x_1,\dots,x_j)$ we call the row vector
\[
\operatorname{row}(u)=\varphi_0\,M_1(x_1)\cdots M_j(x_j)
\]
the reachable row of $u$.

\begin{lemma}\label{app:PF:lem13}
In the situation of \cref{app:PF:lem11}, let $j_0\le\ell$, let $W\ge w_j$ for all $j\le j_0$, and let every coordinate have an alphabet of at most $q$ labels.
\begin{enumerate}[label=(\alph*)]
\item From the matrices $M_j(x)$, $j\le j_0$, one can compute with $O(j_0\,q\,W^{\omega})$ operations a list $\mathcal B$ of at most $w_{j_0}$ prefix tuples of length $j_0$ whose reachable rows form a basis of the span of the reachable rows of all prefix tuples of length $j_0$.
\item $F=0$ if and only if $F[u,v]=0$ for every $u\in\mathcal B$ and every suffix tuple $v$.
\end{enumerate}
\end{lemma}

\begin{proof}
For (a) we construct lists $\mathcal B_j$ with this property for the length $j$, starting from the list $\mathcal B_0$ that contains the empty tuple.
Given $\mathcal B_j$, the candidates for $\mathcal B_{j+1}$ are the tuples $(u,x)$ with $u\in\mathcal B_j$ and $x$ a label of $z_{j+1}$, and their reachable rows are $\operatorname{row}(u)M_{j+1}(x)$.
For any prefix tuple $(u',x)$ of length $j+1$ the row $\operatorname{row}(u')$ is a combination of the rows of $\mathcal B_j$, and multiplication by $M_{j+1}(x)$ is linear.
So the rows of the candidates span all reachable rows of length $j+1$.
We compute the candidate rows for one label $x$ by one product of the matrix of the at most $W$ basis rows with $M_{j+1}(x)$, which costs $O(W^{\omega})$.
Next we apply \cref{app:PF:lem12} to the matrix of the rows selected so far followed by these new rows.
It has at most $2W$ rows and $W$ columns, so this costs $O(W^{\omega})$, and it selects a basis among rows of prefix tuples.
After all labels of $z_{j+1}$ have been treated, the selected tuples form $\mathcal B_{j+1}$.
Each selected row belongs to a prefix tuple, so no linear combination of tuples has to be stored.
The matrices $M_{j+1}(x)$ have at most $W^{2}$ entries, and writing them is within the same bound.

For (b), fix a suffix tuple $v=(x_{j_0+1},\dots,x_\ell)$ and let $\sigma(v)=M_{j_0+1}(x_{j_0+1})\cdots M_\ell(x_\ell)\,\varphi_1$.
By \eqref{eq:PF:big-train}, $F[u,v]=\operatorname{row}(u)\,\sigma(v)$ for every prefix tuple $u$.
This is a linear functional of the reachable row.
If it vanishes on the rows of $\mathcal B$, it vanishes on all reachable rows of length $j_0$, and hence $F[u,v]=0$ for all $u$.
\end{proof}

Part (b) allows the algorithm to stop at the prefix.
The values $F[u,v]$ are computed from the original tables, and the basis is not propagated through the suffix.
If one of them is not zero, it is a nonzero coefficient.

\begin{proof}[Proof of \cref{app:PF:thm3}]
For $m=1$ there is one coefficient, which is computed directly.
Let $m\ge2$.
We remove the terms that have a zero factor table.
Since the hypothesis \eqref{eq:PF:theta} is strict, we may replace $\omega$ by a slightly larger rational number that still satisfies it.
Put $g=1/\omega-\theta_h>0$.

\smallskip\noindent
Case 1: large alphabets.
Let
\[
\beta=\theta_h+\frac g4,\qquad\phi=\frac g4 .
\]
Then $0<\beta<1/2$, because $\beta<\theta_h+g=1/\omega<1/2$, and
\begin{equation}\label{eq:PF:read-bound}
\phi+(1-\phi)\beta\le\theta_h+\frac g2=\frac1\omega-\frac g2 .
\end{equation}
Pad the alphabet to $M=2^{L}$ with $L=\lceil\log_2m\rceil$, and set the factor entries with a label outside the original alphabet to zero, as in \cref{sec:app:PF:advice}.
The elementary coordinates are the $dL$ bits.
The order reads all bits of $t=\lfloor\phi d\rfloor$ groups, chosen arbitrarily, and then proceeds in passes: each pass reads one further bit of every remaining group.
We stop after $\lfloor\beta L\rfloor$ passes, and this defines the prefix.
Write $\beta'=\lfloor\beta L\rfloor/L$ and
\[
s=t+(d-t)\beta' ,
\]
so that the prefix has $sL$ bits and $M^{s}$ prefix tuples.
By \eqref{eq:PF:read-bound}, and since $t\le\phi d$ and $\beta'\le\beta<1$,
\begin{equation}\label{eq:PF:s-bound}
s\le\Bigl(\frac1\omega-\frac g2\Bigr)d .
\end{equation}
By \cref{app:PF:lem11} every term has width at most $M^{s}$ at every position up to the prefix, so $w_j\le NM^{s}$ there.

We bound the width at the prefix itself.
Let $L\ge8/g$, so that $\beta'\ge\beta-1/L\ge\theta_h+g/8$, and let $d\ge8/g$, so that $t\ge gd/8$.
Consider a block of size $k\le h$ that contains $c\ge1$ of the $t$ completely read groups.
Measured in units of $L$ bits, it has read the amount $c+(k-c)\beta'$.
Since $\beta'<1/2$ and $k\le h$, this exceeds half of its size by at least
\[
c+(k-c)\beta'-\frac k2\ge1+(h-1)\beta'-\frac h2=(h-1)(\beta'-\theta_h)\ge\frac{(h-1)g}{8}.
\]
For such a block the smaller of the two numbers of \cref{app:PF:lem11} is the number of unread tuples.
Its exponent is less than the exponent of the read tuples by twice the excess, that is, by at least $(h-1)g/4$.
Every partition has at least $t/h$ blocks that meet the completely read groups.
Therefore every term has width at most
\begin{equation}\label{eq:PF:stop-width}
M^{s-\gamma d},\qquad\gamma=\frac{h-1}{32h}\,g^{2}>0 ,
\end{equation}
at the prefix, because $(t/h)(h-1)g/4\ge\gamma d$.

The algorithm computes the cores of all factors, forms the matrices $M_j(x)$ up to the prefix, and computes the list $\mathcal B$ of \cref{app:PF:lem13}.
It has at most $NM^{s-\gamma d}$ prefix tuples.
It then computes $F[u,v]$ for all $u\in\mathcal B$ and all $M^{d-s}$ suffix tuples $v$, each with $O(Nd)$ operations from the padded tables.
A table has at most $M^{h}$ entries and $hL$ coordinates, so the cores cost $O(NdhL\,M^{3h/2})$ by \cref{app:PF:lem10}.
The propagation costs $O(dL\,(NM^{s})^{\omega})$ by \cref{app:PF:lem13}(a), with $W=NM^{s}$ and $q=2$.
The grid costs
\[
O\bigl(Nd\cdot NM^{s-\gamma d}\cdot M^{d-s}\bigr)=O\bigl(N^{2}d\,M^{(1-\gamma)d}\bigr).
\]
By \eqref{eq:PF:s-bound} we have $\omega s\le(1-\omega g/2)d$.
Put $\epsilon_0=\min(\omega g/2,\gamma)$.
The total is at most $N^{\omega}\poly(d,L)$ times $M^{(1-\epsilon_0)d}+M^{3h/2}$.
Let $m_1=2^{\max(\lceil8/g\rceil,\lceil2/\epsilon_0\rceil)}$.
For $m\ge m_1$ we have $L\ge8/g$, and $M<2m$ gives $M^{(1-\epsilon_0)d}\le2^{d}m^{(1-\epsilon_0)d}\le m^{(1-\epsilon_0/2)d}$.
The term $M^{3h/2}$ has a fixed exponent and is absorbed for large $d$.
A nonzero value $F[u,v]$ is a nonzero coefficient of the padded tensor, so its labels are valid and it is a coefficient of the input.

\smallskip\noindent
Case 2: bounded alphabets, $2\le m<m_1$.
Here the elementary coordinates are the groups, and the prefix is a set $P$ of groups, read in any order.
Fix rational numbers $0<\varrho<\alpha<1/\omega$ and put
\[
\tau=\frac{\varrho^{h}}{2h} .
\]
We look for a set $P$ with $\abs{P}\le\alpha d$ such that every supplied partition has at least $\tau d$ blocks that lie entirely in $P$.

Include every group in $P$ independently with probability $\varrho$.
By the exponential moment bound for sums of independent Bernoulli variables, as in the proof of \cref{app:PF:lem4}, we have $\abs{P}>\alpha d$ with probability at most $e^{-2(\alpha-\varrho)^2d}$.
Fix a partition $\pi$, and let $Y$ be the number of its blocks that lie entirely in $P$.
The blocks are disjoint, so $Y$ is a sum of independent indicator variables, with probabilities $\varrho^{\abs{B}}\ge\varrho^{h}$.
There are at least $d/h$ blocks, so the sum $\mu$ of these probabilities is at least $2\tau d$.
By the Markov inequality for $e^{-Y}$,
\[
\Pr[Y<\tau d]\le e^{\tau d}\,\mathbb{E}\,e^{-Y}=e^{\tau d}\prod_{B\in\pi}\bigl(1-\varrho^{\abs{B}}(1-e^{-1})\bigr)\le e^{\tau d-(1-e^{-1})\mu}\le e^{-(1-2/e)\tau d}.
\]
Let $c>0$ be a constant smaller than $(1-2/e)\tau$.
If $K\le e^{cd}$, the sum of the probabilities of these $K+1$ events is less than $1$ for large $d$.

A set $P$ for which none of the events occurs is found by the method of conditional expectations, deciding for one group after the other whether it belongs to $P$.
When some groups are decided, the size of $P$ is the number of included groups plus a binomial variable, and the conditional probability of $\abs{P}>\alpha d$ is a binomial sum.
For a partition $\pi$, a block with an excluded group lies in $P$ with conditional probability $0$, and a block with no excluded group and $r$ undecided groups with probability $\varrho^{r}$.
These events remain independent for different blocks.
The distribution of $Y$ is obtained by multiplying the polynomials $1-\varrho^{r}+\varrho^{r}x$ over these blocks, and the conditional probability of $Y<\tau d$ is the sum of the coefficients of the powers $x^{y}$ with $y<\tau d$.
All numbers are rational with numerators and denominators of polynomially many bits, since $\varrho$ is a fixed rational number.
For each group we choose the decision for which the sum of the $K+1$ conditional probabilities is smaller.
The sum never increases, and at the end it is an integer below $1$.
So no event occurs.
This takes a number of bit operations polynomial in $K$ and $d$.

With this set $P$ as prefix, every term has width at most $m^{\abs{P}}\le m^{\alpha d}$ at every position up to the prefix, by \cref{app:PF:lem11}.
At the prefix a block that lies entirely in $P$ has one unread tuple, so it contributes the factor $1$ and not the number of its read tuples, which is at least $m$.
Every partition has at least $\tau d$ such blocks, so every term has width at most $m^{\abs{P}-\tau d}$ at the prefix.
The algorithm of Case~1, with groups in place of bits, costs
\[
O\bigl(Ndh\,m^{3h/2}\bigr)+O\bigl(dm\,(Nm^{\alpha d})^{\omega}\bigr)+O\bigl(N^{2}d\,m^{(1-\tau)d}\bigr)
\]
operations.
Since $\omega\alpha<1$, this is a fixed saving for large $d$.

If $K>e^{cd}$, the algorithm computes all coefficients, with $O(Nd\,m^{d})$ operations.
For every fixed $\epsilon>0$ we have $m^{\epsilon d}<m_1^{\epsilon d}<K^{\epsilon\ln(m_1)/c}\le N^{\epsilon\ln(m_1)/c}$, so this is $m^{(1-\epsilon)d}$ times a fixed power of $N$.
Taking for $\epsilon$ the smallest of the savings of the cases proves the theorem.
\end{proof}

The second case of the proof did not use the bound on the alphabet or the condition \eqref{eq:PF:theta} until the number of partitions became large.

\begin{corollary}\label{app:PF:cor4}
For every fixed $h\ge1$ and every exponent $\omega>2$ of square matrix multiplication over $\Bbbk$ there are constants $c,\epsilon>0$ such that the bound of \cref{app:PF:thm3} holds for all alphabets $m$ and for every family of partitions with blocks of size at most $h$ that has at most $e^{cd}$ distinct partitions.
The condition \eqref{eq:PF:theta} is not needed for this family.
\end{corollary}

\begin{proof}
Use the set $P$ of Case~2 of the proof of \cref{app:PF:thm3}, with $\alpha<1/\omega$.
The bounds for the propagation up to the prefix and for the grid hold for every $m$ without padding.
The constants $c$ and $\epsilon$ depend on $h$ through $\tau$.
No dense enumeration is needed on this class.
\end{proof}

The algorithm of \cref{app:PF:thm3} does not propagate row spaces through a prefix that reads about half of every block, where the bound of \cref{app:PF:lem11} on the width is largest.
It stops at an early prefix, where every partition has a deficit, and evaluates the input on a grid there.
The price is the condition \eqref{eq:PF:theta}, which bounds the block size for a fixed $\omega$.
The theorem does not extend to scopes that grow with the degree.

\section{Span recursion and fragmentation of shared DAGs: complete proofs}\label{sec:app:PG}

This appendix contains the complete proofs for the last row of \cref{tab:S15a:regimes}, and for the steps that the proofs of \cref{sec:src:10.7} take from here.
The input is a sum of partition products as in \cref{src:10.1}.
The supplied partitions consist of large blocks, so the tests for small-scope mass of \cref{sec:src:10.6} do not apply to the input as it is given.

The method is the fragmentation described at the beginning of \cref{sec:src:10.7}.
Let $B$ be a large scope.
Collect the products that have a factor on $B$ into $X_B=\sum_jf_j\otimes G_j$, where $f_j$ is the factor on $B$ and $G_j$ is the product of the other factors, and let $H_B$ be the sum of the remaining products.
If the whole sum vanishes, every column of $X_B$ equals the corresponding column of $-H_B$.
A column of $-H_B$ is a sum of products of tables on the pieces of $B$ that are cut out by the blocks of the other partitions.
A few columns of $X_B$ span all its columns.
So it is enough to check these few columns against $-H_B$, and after the check every factor $f_j$ can be replaced by a combination of the checked columns without changing the sum.
The factors on $B$ have then been exchanged for products of tables on pieces of $B$.
To find the few columns one needs zero tests on the set of groups from which $B$ has been removed.
These are recursive calls.
When enough pieces are small, a test for small-scope mass finishes.

The appendix is organized as follows.
\Cref{sec:app:PG:step} proves the two facts of linear algebra behind one step: the search for pivots by at most $r$ zero tests, and the projection that preserves $X_B$.
\Cref{sec:app:PG:terminal} proves the test for small-scope mass at a constant threshold, \cref{app:PG:terminal}, which ends the recursions when the threshold is fixed.
\Cref{sec:app:PG:lists} treats the recursion on explicit lists of products.
Its results are \cref{app:PG:span} for designated scopes with bounded overlaps, \cref{app:PG:linear} for linear block hypergraphs, \cref{app:PG:growing} for overlaps that grow, \cref{app:PG:rounding} for scopes that are close to templates, and \cref{app:PG:twolevel-product} for two levels of designated scopes.
\Cref{app:PG:dag} defines the three operations on shared coefficient DAGs that take the place of the expansion of lists: the filter, the fragmentation with summed contexts, and the batched substitution.
It proves the bound for the growth of the DAG and counts the cost of the recursion in stages that is built from these operations.
\Cref{sec:app:PG:height} contains the fragmentation theorem under the height criterion, \cref{app:PG:height}, and the theorem for two levels with an additive exponent, \cref{app:PG:twolevel}.

The proofs of \cref{sec:src:10.7} use this appendix in the following way.
The span recursion in the proof of \cref{src:10.7:thm1} is the recursion of \cref{app:PG:recursion}, and one step of it is given by \cref{app:PG:pivots,app:PG:step}.
The proof of \cref{src:10.7:thm2} takes its three operations, the bound $S_{i+1}=O(S_i^2)$ and the count of the cost from \cref{app:PG:dag}; the statements are \cref{app:PG:filter,app:PG:contexts,app:PG:substitution,app:PG:staged}, and \cref{app:PG:rem-selected} lists the places where they are used.
When the threshold is fixed, both proofs end with a test for small-scope mass at a constant threshold.
This test is \cref{app:PG:terminal}, and \cref{loc:S15b:fixed-threshold} is a variant of it.

We fix the conventions.
Throughout, $d$ is the number of groups, every group has an alphabet of at most $m\ge2$ labels, and $F$ is a sum of $N$ explicit partition products, as in \cref{sec:src:10.7.1}.
The blocks of the supplied partitions are the original scopes, the partition of a product is its pattern, and $K\le N$ is the number of distinct patterns.
A coordinate of a set $U$ of groups is a tuple of labels, one for each group of $U$.
For an array $T$ on $U$ and a coordinate $w$ of a subset $O\subseteq U$, the restriction of $T$ at $w$ is the array $T|_w$ on $U\setminus O$ with the entries $T|_w[x]=T[(x,w)]$.
For $O=U$ it is the single entry of $T$ at $w$, which we write $T(w)$.
If $f$ is an array on $B$ and $G$ is an array on a set $O$ disjoint from $B$, then $f\otimes G$ is the array on $B\cup O$ with the entries $f[x]\,G(w)$.
A product may carry a scalar coefficient, and we treat the coefficient as a factor with empty scope.
A zero test with witness decides whether an array is zero and, if it is not, returns a coordinate at which the array is not zero.
The constructions of \cref{sec:app:PG:step,sec:app:PG:lists,app:PG:dag} use only the arithmetic of a field $k$.
The tests for small-scope mass are tests over $\F_p$, and wherever one of them is used the field is $\F_p$.
We count operations in the field and accesses to table entries.
The address of a table entry has $O(d\log(2m))$ bits, and this is the source of the factors $\poly(\log(2m))$ in the bounds.

\subsection{The step for one scope}
\label{sec:app:PG:step}

Every recursion of this appendix repeats one step, for one scope $B$ at a time.
The step works with $X_B=\sum_jf_j\otimes G_j$.
The factors $f_j$ are explicit tables on $B$.
The arrays $G_j$ live on the complementary set of groups and are far too large to be written down.
Two operations are available for them: a zero test with witness for a linear combination of the $G_j$, and the evaluation of all $G_j$ at one coordinate.
The first lemma finds, with these two operations, coordinates at which the vectors of values of the $G_j$ form a basis of the span of all such vectors.
We call these coordinates pivots.

\begin{lemma}\label{app:PG:pivots}
Let $k$ be a field, let $O$ be a finite set, and let $G_1,\dots,G_r$ be functions from $O$ to $k$.
For $w\in O$ write $g(w)=(G_1(w),\dots,G_r(w))\in k^r$.
Suppose that a procedure is available which, for a given $\lambda\in k^r$, either reports that $\sum_j\lambda_jG_j$ is identically zero, or returns a point $w\in O$ with $\sum_j\lambda_jG_j(w)\ne0$.
Then at most $r$ calls of this procedure, the evaluation of $g$ at each returned point, and $\poly(r)$ further operations in $k$ produce points $w_1,\dots,w_t$ of $O$ such that $g(w_1),\dots,g(w_t)$ is a basis of the span of all the vectors $g(w)$, $w\in O$.
\end{lemma}

\begin{proof}
We keep two subspaces of $k^r$.
The first is the span $V$ of the vectors $g(w_1),\dots,g(w_t)$ at the points found so far, and these vectors are linearly independent.
The second is a space $Z$ of vectors $\lambda$ for which it has been certified that $\sum_j\lambda_jG_j$ is identically zero.
At the start $t=0$ and both spaces are zero.

Let $V^{\perp}$ be the space of all $\lambda\in k^r$ with $\sum_j\lambda_jG_j(w_s)=0$ for $s=1,\dots,t$.
Its dimension is $r-t$.
It contains $Z$, because a combination that is identically zero vanishes at every point.
If $V^{\perp}\ne Z$, we compute by linear algebra a vector $\lambda\in V^{\perp}\setminus Z$ and call the procedure for $\lambda$.
If it reports zero, we replace $Z$ by $Z+k\lambda$.
If it returns a point $w$, then $\sum_j\lambda_jG_j(w)\ne0$, so the linear form $\lambda$ does not vanish at the vector $g(w)$, whereas it vanishes on $V$.
Hence $g(w)\notin V$, and we put $w_{t+1}=w$.
In both cases the number $t+\dim Z$ increases by one.
Since $Z\subseteq V^{\perp}$ at every moment, $t+\dim Z\le r$, and so the procedure is called at most $r$ times.

When the search stops, $Z=V^{\perp}$.
Every $\lambda\in Z$ vanishes at every vector $g(w)$, $w\in O$.
So every $g(w)$ is annihilated by all linear forms that vanish on $V$, and therefore $g(w)\in V$.
Thus $g(w_1),\dots,g(w_t)$ is a basis of the span of all the vectors $g(w)$.
\end{proof}

The second statement says what is done with the pivots: a few columns are computed and checked, and the factors on $B$ are projected onto the span of these columns.

\begin{proposition}\label{app:PG:step}
Let $B$ and $O$ be disjoint finite sets of groups of alphabet at most $m$.
Let $f_1,\dots,f_r$ be explicit tables on $B$, let $G_1,\dots,G_r$ be arrays on $O$, and let $H$ be an array on $B\cup O$, all over a field $k$.
Put
\[
X=\sum_{j=1}^{r}f_j\otimes G_j,\qquad F=X+H ,
\]
and write $g(w)=(G_1(w),\dots,G_r(w))$ for a coordinate $w$ of $O$.
Let $w_1,\dots,w_t$ be coordinates of $O$ such that $g(w_1),\dots,g(w_t)$ is a basis of the span of all the vectors $g(w)$.
\begin{enumerate}[label=(\roman*)]
\item For every coordinate $w$ of $O$, the column of $X$ at $w$ is the table $X|_w=\sum_jG_j(w)\,f_j$ on $B$.
The columns $X|_{w_1},\dots,X|_{w_t}$ span the column space of $X$, that is, the span of all its columns.
After a renumbering of the pivots, let $v_k=X|_{w_k}$ for $1\le k\le q$ be a maximal linearly independent family among them.
Then $v_1,\dots,v_q$ is a basis of the column space.
\item For every $k$ and every coordinate $x$ of $B$,
\[
F[(x,w_k)]=v_k[x]+H|_{w_k}[x] .
\]
So if $F=0$, then $v_k=-H|_{w_k}$ for all $k$, and a coordinate $x$ of $B$ with $v_k[x]\ne-H|_{w_k}[x]$ gives the nonzero entry $F[(x,w_k)]$.
\item There are coordinates $x_1,\dots,x_q$ of $B$ for which the matrix $(v_k[x_l])_{1\le l,k\le q}$ is invertible.
For a table $f$ on $B$ let $Pf=\sum_ka_kv_k$, where $(a_1,\dots,a_q)$ is the solution of the equations $\sum_ka_kv_k[x_l]=f[x_l]$ for $1\le l\le q$.
The map $P$ is linear, it fixes every table of the column space of $X$, and
\[
\sum_{j=1}^{r}(Pf_j)\otimes G_j=X .
\]
\item Given the vectors $g(w_1),\dots,g(w_t)$, the tables $v_k$, the coordinates $x_l$, the coefficients $a_{jk}$ in $Pf_j=\sum_ka_{jk}v_k$ and the tables $Pf_j$ are computed in $O(r^3m^{\abs{B}})$ operations.
\end{enumerate}
\end{proposition}

\begin{proof}
(i) The entry of $X$ at $(x,w)$ is $\sum_jf_j[x]\,G_j(w)$, which gives the formula for $X|_w$.
Let $\Lambda$ be the linear map from $k^r$ to the space of tables on $B$ that sends the $j$-th unit vector to $f_j$.
Then $X|_w=\Lambda(g(w))$.
Hence the column space is the image under $\Lambda$ of the span of all the $g(w)$, and this span is generated by $g(w_1),\dots,g(w_t)$.
So the column space is spanned by the tables $\Lambda(g(w_s))=X|_{w_s}$, and a maximal linearly independent family among them is a basis.

(ii) This is the equation $F=X+H$ at the coordinate $(x,w_k)$.

(iii) The matrix with $q$ columns whose columns are the tables $v_k$, with one row for each coordinate of $B$, has rank $q$.
So it has $q$ linearly independent rows, and we take for $x_1,\dots,x_q$ the coordinates of these rows.
The equations for $(a_k)$ then have exactly one solution, and it depends linearly on $f$; so $P$ is linear.
For $f=v_k$ the solution is the $k$-th unit vector, so $Pv_k=v_k$, and $P$ fixes the span of the $v_k$, which is the column space by (i).
For every coordinate $w$ of $O$ the column of $\sum_j(Pf_j)\otimes G_j$ at $w$ is
\[
\sum_jG_j(w)\,Pf_j=P\Bigl(\sum_jG_j(w)\,f_j\Bigr)=P\bigl(X|_w\bigr)=X|_w ,
\]
because $X|_w$ lies in the column space.
Two arrays with the same columns are equal.

(iv) We have $t\le r$ and $q\le t$.
The $t$ columns $X|_{w_s}$ are combinations of $r$ tables with $m^{\abs{B}}$ entries at most, which costs $O(r^2m^{\abs{B}})$ operations.
Gaussian elimination on the matrix of these columns selects the family $v_k$ and the rows $x_l$ in $O(r^2m^{\abs{B}})$ operations.
The coefficients $a_{jk}$ are found by solving $r$ systems with the same invertible matrix of size $q$, in $O(r^3)$ operations, and the $r$ tables $Pf_j=\sum_ka_{jk}v_k$ cost $O(r^2m^{\abs{B}})$ operations.
\end{proof}

We use the proposition in the following form.
Suppose that all the equalities $v_k=-H|_{w_k}$ of (ii) have been checked and hold.
Then
\begin{equation}\label{eq:PG:replacement}
F=\sum_{j=1}^{r}(Pf_j)\otimes G_j+H,\qquad Pf_j=-\sum_{k=1}^{q}a_{jk}\,H|_{w_k} .
\end{equation}
The first equation is (iii) and does not use the checks.
It holds whether or not $F$ is zero.
The second equation expresses each new factor on $B$ by restrictions of $H$, and it is here that the checks are used.
If $q=0$, the column space is zero, $X=0$, and every $Pf_j$ is the zero table.
The recursions below differ in the way in which they represent the arrays $G_j$ and the restrictions $H|_{w_k}$.

\subsection{Small-scope mass at a constant threshold}
\label{sec:app:PG:terminal}

The recursions of this appendix reduce their input to a list of partition products in which the blocks of size at most $b$ cover a constant fraction of the groups, in every product.
For a fixed $b$ such a list can be tested at a cost that is polynomial in its length, for every alphabet.
The reason is that one explicit weighting of the groups gives every partition of this kind a margin in the sense of \cref{src:10.4:def1}.
The weighting gives a positive weight to a fraction of about $1/(b+1)$ of the groups, and a small negative weight to all the others.
The total weight of a block with $s\le b$ groups, of which $k$ are positive, is then half the difference between the integer $k$ and a number close to $s/(b+1)$, and $s/(b+1)$ is not close to an integer.
Since the weighting is known, the third part of \cref{src:10.4:thm1} applies.

\begin{theorem}\label{app:PG:terminal}
Fix a prime $p$, an integer $b\ge1$ and a constant $0<\theta\le1$.
Let $F$ be a sum of $M\ge1$ explicit partition products over $\F_p$ on $D$ groups of alphabet at most $m\ge2$.
Assume that in the partition of every product the blocks of size at most $b$ cover at least $\theta D$ groups, and that $D\ge2b(b+1)$.
Put
\[
q=\Bigl\lfloor\frac{D}{b+1}\Bigr\rfloor,\qquad\rho=\frac{q}{D},
\]
and let $w$ be the vector with the entry $(1-\rho)/2$ at $q$ of the groups and the entry $-\rho/2$ at the other $D-q$ groups.
The choice of the $q$ groups is arbitrary.
\begin{enumerate}[label=(\roman*)]
\item The vector $w$ lies in $[-1/2,1/2]^D$, its entries add up to zero, and every set $B$ of groups with $1\le\abs{B}\le b$ satisfies
\[
\Bigl\lvert\sum_{i\in B}w_i\Bigr\rvert\ge\frac{1}{4(b+1)} .
\]
\item Every pattern $\pi$ of the input has the margin
\[
D_\pi(w)=\sum_{B\in\pi}\,\Bigl\lvert\sum_{i\in B}w_i\Bigr\rvert\ \ge\ \frac{\theta D}{4b(b+1)} .
\]
\item Every block of every pattern of the input has size at most $(1-\theta/2)D$.
\item There is a deterministic zero test with witness, returning a coefficient of $F$, in time
\[
\poly_{p,b,\theta}\bigl(M,D,\log(2m)\bigr)\,m^{(1-\xi)D},
\]
where $\xi>0$ depends only on $p$, $b$ and $\theta$.
\end{enumerate}
\end{theorem}

\begin{proof}
(i) The $q$ positive entries add up to $q(1-\rho)/2$ and the other entries to $-(D-q)\rho/2$.
The sum is $q/2-D\rho/2=0$, because $D\rho=q$.
We have $0\le\rho\le1/(b+1)\le1/2$, so both entries lie in $[-1/2,1/2]$.

Let $B$ be a set of $s$ groups with $1\le s\le b$, and let $k$ of its groups carry the positive entry.
Then
\[
\sum_{i\in B}w_i=\frac{k(1-\rho)}{2}-\frac{(s-k)\rho}{2}=\frac{k-s\rho}{2} .
\]
The number $s/(b+1)$ is one of $1/(b+1),2/(b+1),\dots,b/(b+1)$, so its distance from every integer is at least $1/(b+1)$.
By the definition of $q$ we have $D/(b+1)-1<q\le D/(b+1)$, that is,
\[
0\le\frac{1}{b+1}-\rho<\frac1D .
\]
So $s\rho$ differs from $s/(b+1)$ by less than $s/D\le b/D$, and
\[
\abs{k-s\rho}\ \ge\ \frac{1}{b+1}-\frac{b}{D}\ \ge\ \frac{1}{2(b+1)} .
\]
The last inequality is the hypothesis $D\ge2b(b+1)$.
Dividing by two gives the claim.

(ii) In a pattern $\pi$ the blocks of size at most $b$ cover at least $\theta D$ groups, and each of them has at most $b$ groups.
So there are at least $\theta D/b$ such blocks, and by (i) each contributes at least $1/(4(b+1))$ to $D_\pi(w)$.

(iii) A block larger than $b$ is disjoint from the blocks of size at most $b$ of its pattern, which cover at least $\theta D$ groups.
So its size is at most $(1-\theta)D$.
A block of size at most $b$ has at most $b\le D/(2(b+1))\le D/4$ groups, and $D/4\le(1-\theta/2)D$ because $\theta\le1$.

(iv) Choose rational numbers $\eta_0$ and $\gamma_0$ with $0<\eta_0\le\theta/2$ and $0<\gamma_0\le\theta/(4b(b+1))$; then $\eta_0<1$ and $\gamma_0<1/2$.
By (iii) all scopes of the input have size at most $(1-\eta_0)D$.
By (i) and (ii) the vector $w$ is a fractional cut of sum zero under which every pattern of the input has margin at least $\gamma_0D$.
Its entries are rational numbers with denominator $2D$, so its encoding has length polynomial in $D$.
We supply $w$ to the algorithm of \cref{src:10.4:thm1}(iii), on $D$ groups and with the constants $\eta_0$ and $\gamma_0$.
That algorithm first rounds the supplied vector to a constant denominator.
It is a deterministic zero test whose witness is a nonzero coefficient of its input, and its running time is of the form \eqref{eq:S15a:margin-time} with a term exponent that is a constant depending only on $p$, $\eta_0$ and $\gamma_0$.
This is the bound of (iv).

\Cref{src:10.4:thm1} is stated for groups of one common alphabet $m$.
If the alphabets of the groups differ, we pad every table with zeros to the alphabet $m$.
Every group lies in the scope of one factor of each product, so the padded sum vanishes at every coordinate that contains a label outside the original alphabet of its group.
A nonzero coefficient of the padded sum is therefore a coefficient of $F$.
\end{proof}

The theorem needs $D\ge2b(b+1)$.
For a smaller number of groups the cost of dense evaluation is $m^D$, with $D$ bounded in terms of $b$, and no saving follows from the mass alone: for $D=b=1$ a single table on the one group has mass one and must be read completely.
When the scopes are bounded away from $D$, the test for a fixed number of groups of \cref{src:8.1} covers this range.

\begin{corollary}\label{app:PG:terminal-all}
Fix a prime $p$, an integer $b\ge1$ and constants $0<\theta\le1$ and $0<\eta<1$.
Let $F$ be a sum of $M\ge1$ explicit partition products over $\F_p$ on $D\ge1$ groups of alphabet at most $m\ge2$.
Assume that in the partition of every product the blocks of size at most $b$ cover at least $\theta D$ groups, and that every scope has size at most $(1-\eta)D$.
Then there is a deterministic zero test with witness, returning a coefficient of $F$, in time
\[
(M+2)^{O_{p,b,\theta,\eta}(1)}\,\poly\bigl(D,\log(2m)\bigr)\,m^{(1-\epsilon)D},
\]
where $\epsilon>0$ depends only on $p$, $b$, $\theta$ and $\eta$.
\end{corollary}

\begin{proof}
If $D\ge2b(b+1)$, this is \cref{app:PG:terminal}(iv).
If $D<2b(b+1)$, the number of groups is bounded in terms of $b$.
The test of \cref{src:8.1}(i) for a fixed number of groups then costs at most $M_0\,(M+D+2)^{\exp(O(D))}$ operations, where $M_0\le m^{(1-\eta)D}$ is the size of the largest table.
The exponent $\exp(O(D))$ is bounded by a constant that depends only on $b$.
So the bound holds with $\epsilon=\min(\xi,\eta)$.
\end{proof}

\begin{remark}\label{app:PG:rem-threshold}
\Cref{loc:S15b:fixed-threshold} is the statement of \cref{app:PG:terminal-all} on the full set of $d$ groups.
Its proof uses another explicit vector: the weight $1/2$ at $\floor{d/(2b+1)}$ of the groups and one constant negative weight at all the others, with the margin $\delta d/(4(2b+1))$ in place of $\theta D/(4b(b+1))$.
Either vector can be used below.
The resulting constants $\xi$ and $\epsilon$ differ, and no statement of this appendix depends on their values.
\end{remark}

\subsection{The span recursion on explicit lists}
\label{sec:app:PG:lists}

In this subsection the tensor is kept as an explicit list of at most $N$ partition products.
A family $\mathcal L$ of original scopes is designated for fragmentation.
An invocation of the recursion fragments each designated scope of its list once, by the step of \cref{sec:app:PG:step}, and it multiplies out the replacements only at its end.
The queries of the step are made on the list as it stands, before anything is multiplied out, so a query has at most $N$ products again.
The number of products therefore does not grow along the recursion, and the expansion happens once, at the end of each invocation.

Let $\mathcal L$ be a set of original scopes, each of size at least $\ell\ge1$.
We call its members designated.
The further hypotheses on $\mathcal L$ differ from theorem to theorem, and the recursion itself does not use them.

\begin{definition}\label{app:PG:recursion}
Fix the input, the designated family $\mathcal L$, a number $0<\sigma\le1$, and a zero test with witness for explicit lists of partition products, which we call the terminal test.
The span recursion is the following procedure.
An invocation receives a set $U$ of $D$ groups, its surviving domain, and a list of at most $N$ partition products on $U$.
The sum of the list is the tensor of the invocation.
The first invocation receives the input on all $d$ groups.
\begin{enumerate}[label=(\alph*)]
\item If $D\le(1-\sigma)d$, the invocation evaluates its tensor at all coordinates of $U$ and returns a coordinate with a nonzero value if there is one.
We call this the dense cutoff, and we say that the invocation is above the cutoff if $D>(1-\sigma)d$.
\item Above the cutoff the invocation processes, one after the other and in any order, every designated scope that is a block of at least one of its products.
Let $B$ be such a scope.
Number the products that have $B$ as a block from $1$ to $r$, let $f_j$ be the factor of the $j$-th of them on $B$, and let $G_j$ be the product of its other factors, which is an array on $U\setminus B$.
Let $H_B$ be the sum of the products that do not have $B$ as a block.
The tensor of the invocation is $X_B+H_B$ with $X_B=\sum_jf_j\otimes G_j$.
The invocation finds pivots $w_1,\dots,w_t$ by \cref{app:PG:pivots}.
The procedure that is called for a vector $\lambda$ is a new invocation of the recursion, on the domain $U\setminus B$ and with the list of the products $\lambda_jG_j$ for those $j$ with $\lambda_j\ne0$.
We call it a query.
If $U=B$, the $G_j$ are scalars, and the procedure evaluates a scalar.
The invocation then forms the columns $v_k=X_B|_{w_k}$ of \cref{app:PG:step}(i) and the tables $H_B|_{w_k}$, and it checks the equalities $v_k=-H_B|_{w_k}$ at all coordinates of $B$.
If a check fails at a coordinate $x$, the invocation returns $(x,w_k)$.
Otherwise it replaces every factor $f_j$ by the explicit table $Pf_j$ of \cref{app:PG:step}(iii), and it stores the expression of $Pf_j$ in \eqref{eq:PG:replacement}.
\item When all these scopes have been processed, the invocation replaces every factor on a processed scope by its stored expression and multiplies out.
The result is an explicit list of partition products, which we call the expanded list.
The invocation applies the terminal test to it and returns its answer.
\end{enumerate}
\end{definition}

In step (b) the table $H_B|_w$ is obtained as follows.
Let $\prod_Cf_C$ be a product of the invocation that does not have $B$ as a block, where $C$ runs over the blocks of its pattern.
Its restriction at $w$ is the product of the tables $f_C|_w$.
The table $f_C|_w$ is a table on the piece $C\cap B$; its entries are those entries of $f_C$ at which the groups of $C\setminus B$ carry the labels of $w$.
If $C\cap B$ is empty, $f_C|_w$ is a scalar.
So $H_B|_w$ is given as a sum of at most $N$ products of tables on pieces of $B$, and the stored expression of $Pf_j$ is
\begin{equation}\label{eq:PG:stored}
Pf_j=-\sum_{k=1}^{q}a_{jk}\sum\ \prod_{C}f_C|_{w_k} ,
\end{equation}
where the inner sum runs over the products that do not have $B$ as a block.
When the scalar $\lambda_j$ of a query is combined with $G_j$, it is kept as the coefficient of the product, so no table is copied or changed.
A query works on its own copies of the tables that it changes.

The first lemma describes the lists that occur.

\begin{lemma}\label{app:PG:lem-shape}
Consider an invocation of the span recursion, with surviving domain $U$.
There are pairwise disjoint designated scopes $B_1,\dots,B_n$, with $n\ge0$, whose union is the complement of $U$ in the set of all groups, such that every product of the invocation arises as follows from an original product: the pattern $\pi$ of the original product has $B_1,\dots,B_n$ among its blocks, and the product of the invocation consists of a scalar and of one table on each block of $\pi$ that lies in $U$.
Consequently the following hold.
\begin{enumerate}[label=(\roman*)]
\item The pattern of a product of the invocation is the restriction $\pi|_U=\{C\in\pi:C\subseteq U\}$ of an original pattern $\pi$ that has $B_1,\dots,B_n$ among its blocks.
The invocation has at most $N$ products and at most $K$ distinct patterns.
\item Every scope of the invocation is an original scope, and all its tables have at most $m^h$ entries.
\item If $B\subseteq U$ and $\pi$ is as in (i), then $C\cap B=\emptyset$ for the blocks $C$ of $\pi$ that do not lie in $U$.
So the pieces of $B$ cut out by $\pi|_U$ are the pieces cut out by $\pi$.
\end{enumerate}
\end{lemma}

\begin{proof}
For the first invocation $n=0$ and the claim is trivial.
Suppose that the claim holds for an invocation on $U$, and consider a query that it makes while it processes $B$.
The steps for the scopes processed before $B$ have replaced tables by other tables on the same scopes, and they have changed nothing else.
The products of the query are the products of the invocation that have $B$ as a block, with the factor on $B$ deleted and with a scalar.
So the claim holds for the query, with the scopes $B_1,\dots,B_n,B$; here $B$ is designated, it lies in $U$, and it is a block of the original patterns concerned.
The three consequences are immediate: for (iii), a block of $\pi$ that does not lie in $U$ is one of the $B_s$, and these are disjoint from $U$.
\end{proof}

The second lemma says that a step is exact.

\begin{lemma}\label{app:PG:lem-exact}
Consider an invocation above the cutoff, suppose that all its queries are answered correctly, and let $B$ be a designated scope that it processes.
\begin{enumerate}[label=(\roman*)]
\item If the step for $B$ returns a coordinate, the tensor of the invocation is not zero at this coordinate.
\item Otherwise the step does not change the tensor of the invocation, and the only tables that it changes are those of the factors on $B$.
\item In the second case, the stored expression \eqref{eq:PG:stored} of each new factor on $B$ is a sum of at most $N^2$ products.
Each of them is a scalar times a product of tables on the nonempty pieces $C\cap B$, where $C$ runs over the blocks of the pattern of one product of the invocation that does not have $B$ as a block.
These pieces partition $B$.
\item The stored expressions stay valid until the end of the invocation: at step (c) every factor on a processed scope is equal to its stored expression.
\end{enumerate}
\end{lemma}

\begin{proof}
We apply \cref{app:PG:pivots,app:PG:step} with $O=U\setminus B$, $X=X_B$ and $H=H_B$.
The procedure of \cref{app:PG:pivots} is the query, which by assumption is a correct zero test with witness for $\sum_j\lambda_jG_j$.
The vector $g(w)$ is computed by evaluating the $r$ products $G_j$ at $w$.
So the pivots have the property required in \cref{app:PG:step}.
Part (i) is \cref{app:PG:step}(ii).
If all checks succeed, \eqref{eq:PG:replacement} shows that the replacement of the $f_j$ by the $Pf_j$ does not change $X_B+H_B$.
The products of $H_B$ and the arrays $G_j$ have no factor on $B$, so no other table is involved.
This is (ii).

For (iii), let $\prod_Cf_C$ be a product that does not have $B$ as a block, with pattern $\pi'$.
The blocks of $\pi'$ partition $U$, and $B\subseteq U$, so the nonempty pieces $C\cap B$ partition $B$.
The number of products in \eqref{eq:PG:stored} is at most $q$ times the number of products without the block $B$, hence at most $r(N-r)\le N^2$.

For (iv), the later steps of the invocation process designated scopes other than $B$, and by (ii) they change only tables on those scopes.
The stored expression of $Pf_j$ consists of scalars and of explicit tables that were computed when $B$ was processed.
It is equal to the explicit table $Pf_j$, by \eqref{eq:PG:replacement}, and this table is not changed again.
\end{proof}

A piece $C\cap B$ is a proper subset of $B$ unless the block $C$ properly contains $B$.
Under the hypotheses of the theorems below no original scope properly contains a designated scope, so all pieces are proper.

\begin{lemma}\label{app:PG:lem-expanded}
Consider an invocation above the cutoff, on a domain $U$ of $D$ groups, that reaches step (c), and suppose that all its queries are answered correctly.
\begin{enumerate}[label=(\roman*)]
\item The sum of the expanded list is the tensor of the invocation.
\item The expanded list has at most $N^{1+2D/\ell}$ products.
\item Let an expanded product come from a product of the invocation with pattern $\pi|_U$.
Its partition consists of the blocks of $\pi|_U$ that are not designated and, for each designated block $B$ of $\pi|_U$, of the nonempty pieces $C\cap B$, where $C$ runs over the blocks of one pattern $\pi'_B$ of the invocation that does not have $B$ as a block.
\item The expanded list has at most $K^{1+D/\ell}$ distinct patterns.
\end{enumerate}
\end{lemma}

\begin{proof}
(i) By \cref{app:PG:lem-exact}(ii) the list with the projected tables still has the tensor of the invocation as its sum.
By \cref{app:PG:lem-exact}(iv) every projected table is equal to its stored expression.
Substituting the expressions and multiplying out is an application of the distributive law.

(ii) The designated blocks of one product are disjoint subsets of $U$ of size at least $\ell$, so there are at most $D/\ell$ of them.
Every designated block of a product has been processed, and its factor is replaced by a sum of at most $N^2$ products.
A product of the invocation therefore gives at most $(N^2)^{D/\ell}$ expanded products, and there are at most $N$ products.

(iii) This is \cref{app:PG:lem-exact}(iii), applied to each designated block of the product.

(iv) By (iii) the partition of an expanded product is determined by the pattern $\pi|_U$ and by one pattern $\pi'_B$ of the invocation for each of the at most $D/\ell$ designated blocks $B$ of $\pi|_U$.
The tables, the pivots and the coefficients do not enter.
By \cref{app:PG:lem-shape}(i) there are at most $K$ patterns to choose from each time.
\end{proof}

A factor whose projection is the zero table has the empty sum as stored expression.
A product with such a factor gives no expanded product, and the counts above remain true.

\begin{lemma}\label{app:PG:lem-count}
\begin{enumerate}[label=(\roman*)]
\item A query of an invocation on $D$ groups is an invocation on at most $D-\ell$ groups, and an invocation makes at most $Nd/\ell$ queries.
The recursion has depth at most $d/\ell$, and it has at most $(Nd+1)^{1+d/\ell}$ invocations.
\item Apart from its queries and from the terminal test, an invocation above the cutoff on $D$ groups uses at most $\poly(N,d)\,m^h+O\bigl(d\,N^{1+2D/\ell}\bigr)$ operations.
An invocation that is not above the cutoff uses at most $\poly(N,d)\,m^{(1-\sigma)d}$ operations.
\end{enumerate}
\end{lemma}

\begin{proof}
(i) A query for the scope $B$ has the domain $U\setminus B$, and $\abs{B}\ge\ell$.
By \cref{app:PG:pivots} the number of queries for $B$ is at most the number $r$ of products that have $B$ as a block.
The sum of these numbers over the designated scopes $B$ is the number of pairs of a product and a designated block of it, which is at most $ND/\ell\le Nd/\ell$.
Along a chain of nested queries the domain loses at least $\ell$ groups each time, so the depth is at most $d/\ell$.
The number of invocations at depth $n$ is at most $(Nd/\ell)^n$, and the sum of these numbers for $n\le d/\ell$ is at most $(Nd+1)^{1+d/\ell}$.

(ii) Let $B$ be a designated scope that the invocation processes; there are at most $Nd/\ell$ such scopes, and $\abs{B}\le h$.
Choosing the vectors $\lambda$ takes $\poly(N)$ operations, and the evaluation of $g$ at one pivot takes $O(Nd)$ accesses to tables.
The linear algebra of \cref{app:PG:step}(iv) costs $O(N^3m^{\abs{B}})$ operations.
For each of the at most $N$ pivots, the tables $f_C|_{w_k}$ of the at most $N$ products without the block $B$ have at most $m^{\abs{B}}$ entries each, and there are at most $d$ of them in a product.
Evaluating the sum of these products at all coordinates of $B$, for the check, costs $O(Nd\,m^{\abs{B}})$ operations for each pivot.
The expanded list is written with references to these tables, at $O(d)$ operations for each expanded product, and \cref{app:PG:lem-expanded}(ii) bounds their number.
Below the cutoff the tensor is evaluated at $m^{D}$ coordinates with $D\le(1-\sigma)d$, and one evaluation costs $O(Nd)$ operations.
\end{proof}

The first theorem assumes that every designated scope meets every other original scope in at most $b$ groups.
Then all pieces of a designated scope are small, and the terminal test is the test of \cref{sec:app:PG:terminal}.
Nothing is assumed about two large scopes that are both not designated.

\begin{theorem}\label{app:PG:span}
Fix a prime $p$, constants $0<\eta<1$ and $0<\delta\le1$, and an integer $b\ge1$.
Let $F$ be a sum of $N$ explicit partition products over $\F_p$ on $d$ groups of alphabet at most $m\ge2$, with all original scopes of size at most $h\le(1-\eta)d$.
Let a family $\mathcal L$ of designated original scopes be supplied, each of size at least $\ell>b$, with the following two properties.
\begin{enumerate}[label=(\arabic*)]
\item For every $B\in\mathcal L$ and every original scope $C\ne B$ in the entire list, $\abs{B\cap C}\le b$.
\item In every original product, the blocks that belong to $\mathcal L$ or have size at most $b$ cover at least $\delta d$ groups.
\end{enumerate}
Then for all sufficiently large $d$ there is a deterministic zero test with witness, returning a coefficient of the original input, in time
\begin{equation}\label{eq:PG:span-time}
(N+2)^{O_{p,b,\eta,\delta}(1+d/\ell)}\,(d+2)^{O_{p,b,\eta,\delta}(1+d/\ell)}\,\poly(\log(2m))\,m^{(1-\epsilon)d},
\end{equation}
with a fixed $\epsilon>0$ that depends only on $p$, $b$, $\eta$ and $\delta$.
Moreover the following hold.
\begin{enumerate}[label=(\roman*)]
\item If $\ell=\ell(d)\to\infty$, the term exponent is $o(d)$ with a factor polynomial in the degree, uniformly in $m$, by the fallback of \cref{src:10.1:cor1} for a small number of terms.
\item If $\ell/\log d\to\infty$, the same follows from \eqref{eq:PG:span-time} alone.
\item Suppose that every original scope has size at most $b$ or at least $\ell$, and that any two distinct original scopes larger than $b$ meet in at most $b$ groups.
Then the family of all original scopes larger than $b$ satisfies (1) and (2), with $\delta=1$.
\end{enumerate}
\end{theorem}

No condition is imposed on the intersection of two large scopes that are not designated.
The family $\mathcal L$ need not be laminar, and a scope may occur in any number of products and of patterns.
The premise is essential for the method.
The balanced Walsh bipartitions of \cref{src:10.4:prop2} have no designated scopes with bounded overlaps, and the theorem says nothing about them.

The proof runs the span recursion with the cutoff $\sigma=\delta/2$.
The two hypotheses are inherited by every invocation, the first because an invocation only contains original scopes, and the second up to the number of groups that have been removed.
Above the cutoff at least half of the promised mass is left, and after the expansion this mass lies in blocks of size at most $b$.

\begin{proof}
We run the span recursion of \cref{app:PG:recursion} with the family $\mathcal L$, with $\sigma=\delta/2$, and with the test of \cref{app:PG:terminal} for $\theta=\delta/2$ as the terminal test.
We assume $d\ge4b(b+1)$.

\smallskip\noindent
Step 1: pieces are small.
Consider an invocation above the cutoff and a designated scope $B$ that it processes.
By \cref{app:PG:lem-shape}(ii) every scope $C$ of the invocation is an original scope.
If $C\ne B$, then $\abs{C\cap B}\le b$ by hypothesis (1).
Since $\abs{B}\ge\ell>b$, no piece $C\cap B$ equals $B$, and in particular no scope of the invocation properly contains $B$.
So in \cref{app:PG:lem-exact}(iii) and \cref{app:PG:lem-expanded}(iii) all pieces have size at most $b$.

\smallskip\noindent
Step 2: the mass of the expanded list.
Let the invocation have the domain $U$, with $D>(1-\delta/2)d$ groups, and let $B_1,\dots,B_n$ be the designated scopes of \cref{app:PG:lem-shape}, whose union has $d-D$ groups.
Consider a product of the invocation, with pattern $\pi|_U$.
By hypothesis (2) the blocks of $\pi$ that belong to $\mathcal L$ or have size at most $b$ cover at least $\delta d$ groups.
The blocks $B_1,\dots,B_n$ are among them, and all other blocks of $\pi$ lie in $U$.
So the blocks of $\pi|_U$ that belong to $\mathcal L$ or have size at most $b$ cover at least
\[
\delta d-(d-D)>\delta d/2\ge(\delta/2)D
\]
groups.
By \cref{app:PG:lem-expanded}(iii) and Step 1, an expanded product that comes from this product keeps the blocks of $\pi|_U$ of size at most $b$, and each designated block of $\pi|_U$ is replaced by pieces of size at most $b$ that partition it.
Hence in every expanded product the blocks of size at most $b$ cover at least $(\delta/2)D$ groups.
The other blocks of the expanded products are original scopes that are neither designated nor small, and nothing is assumed about them.

\smallskip\noindent
Step 3: the terminal test.
Above the cutoff $D>(1-\delta/2)d\ge d/2\ge2b(b+1)$.
By Step 2 and by \cref{app:PG:lem-expanded}(ii) the expanded list satisfies the hypotheses of \cref{app:PG:terminal} on its $D$ groups, with $\theta=\delta/2$ and with $M\le N^{1+2d/\ell}$ products.
The relative bound on the scopes that the test needs is part (iii) of that theorem and follows from the mass.
So the terminal test is a correct zero test with witness for the expanded list, and its cost is
\[
\poly_{p,b,\delta}\bigl(M,D,\log(2m)\bigr)\,m^{(1-\xi)D}\le(N+2)^{O_{p,b,\delta}(1+d/\ell)}\,\poly(d,\log(2m))\,m^{(1-\xi)d} .
\]

\smallskip\noindent
Step 4: correctness.
We show by induction on the number $D$ of groups of the domain that every invocation is a correct zero test with witness for its tensor.
Below the cutoff this holds because all coefficients are evaluated.
Above the cutoff every query is an invocation on a smaller domain, so it is correct by induction.
By \cref{app:PG:lem-exact}(i) a coordinate returned after a failed check is a nonzero coefficient of the tensor.
If no check fails, the expanded list has the tensor as its sum by \cref{app:PG:lem-expanded}(i), and the terminal test decides correctly by Step 3.
The tensor of the first invocation is $F$, so a witness that it returns is a coefficient of the original input.

\smallskip\noindent
Step 5: the cost.
By \cref{app:PG:lem-count}(i) there are at most $(Nd+1)^{1+d/\ell}\le(N+2)^{1+d/\ell}(d+2)^{1+d/\ell}$ invocations.
By \cref{app:PG:lem-count}(ii) and Step 3, the time of one invocation, apart from its queries, is at most
\[
(N+2)^{O_{p,b,\delta}(1+d/\ell)}\,\poly(d,\log(2m))\,\bigl(m^{h}+m^{(1-\delta/2)d}+m^{(1-\xi)d}\bigr) .
\]
Since $h\le(1-\eta)d$, the product of the two bounds is \eqref{eq:PG:span-time} for every fixed $\epsilon\le\min(\eta,\xi,\delta/2)$; the factor $\poly(d)$ is absorbed by the power of $d+2$.

\smallskip\noindent
Step 6: the three consequences.
For (i), let $\gamma$ be the constant of \cref{src:10.1:cor1}.
If $N\le d^{\gamma}$, we use \cref{src:10.1:cor1}(i) directly; it has a polynomial dependence on $N$ and on $d$ and a fixed saving.
Otherwise $d<N^{1/\gamma}$ and $d+2\le(N+2)^{1+1/\gamma}$, so \eqref{eq:PG:span-time} is at most $(N+2)^{O(1+d/\ell)}\,\poly(\log(2m))\,m^{(1-\epsilon)d}$, and $1+d/\ell=o(d)$ when $\ell\to\infty$.
We take the smaller of the two savings.

For (ii), if $\ell/\log d\to\infty$, then $(d+2)^{O(1+d/\ell)}=\poly(d)\,2^{o(d)}\le\poly(d)\,m^{o(d)}$.
So \eqref{eq:PG:span-time} is $(N+2)^{o(d)}\,\poly(d,\log(2m))\,m^{(1-\epsilon)d+o(d)}$.

For (iii), let $\mathcal L$ consist of all original scopes larger than $b$; they have size at least $\ell$.
Let $B\in\mathcal L$ and let $C\ne B$ be an original scope.
If $C$ is larger than $b$, then $\abs{B\cap C}\le b$ by assumption, and otherwise $\abs{B\cap C}\le\abs{C}\le b$.
This is (1).
Every block of every pattern is in $\mathcal L$ or has size at most $b$, so (2) holds with $\delta=1$.
\end{proof}

\subsubsection{Linear block hypergraphs}
\label{sec:app:PG:linear}

For one geometry the same recursion gives a sharper statement.
Suppose that any two distinct blocks with more than one group meet in at most one group; the blocks then form what is called a linear hypergraph.
All pieces of a block are single groups, and the expanded list consists of products of tables on single groups.
We call such a product a singleton product.
A sum of singleton products can be tested by a direct computation, which needs no finite field and no saving in the alphabet.
The resulting test costs the size of the largest table times a factor that depends on $N$ and $d$ only, over every field.

\begin{lemma}\label{app:PG:prefix}
Let $k$ be a field.
Let $T$ be a sum of $M$ singleton products on a set of $D$ groups of alphabet at most $m$, numbered $1,\dots,D$:
\[
T[u]=\sum_{a=1}^{M}c_a\prod_{i=1}^{D}\varphi_{a,i}[u_i],
\]
with explicit scalars $c_a\in k$ and explicit vectors $\varphi_{a,i}$.
There is a deterministic zero test with witness for $T$ that uses $\poly(M,D)\,m$ operations in $k$.
\end{lemma}

\begin{proof}
For $0\le j\le D$ and labels $u_1,\dots,u_j$ of the first $j$ groups, let $e(u_1,\dots,u_j)\in k^M$ be the vector whose entry at $a$ is $c_a\prod_{i\le j}\varphi_{a,i}[u_i]$.
For $j=0$ this is the vector $(c_a)_a$.
Let $V_j\subseteq k^M$ be the span of all the vectors $e(u_1,\dots,u_j)$.
The algorithm computes, for $j=0,1,\dots,D$ in turn, a list of prefixes $(u_1,\dots,u_j)$ whose vectors form a basis of $V_j$.

For $j=0$ the list consists of the empty prefix, or it is empty if all $c_a$ vanish.
Suppose that the list for $j$ is known.
For a label $x$ of the group $j+1$ let $\psi_x\in k^M$ be the vector with the entries $\varphi_{a,j+1}[x]$.
Then
\[
e(u_1,\dots,u_j,x)=e(u_1,\dots,u_j)\circ\psi_x ,
\]
where $\circ$ is the product of vectors entry by entry.
The algorithm forms these vectors for all prefixes of the list and all labels $x$, and it selects among them, by elimination, a maximal linearly independent family; the prefixes of the selected vectors form the list for $j+1$.
The selected vectors span $V_{j+1}$.
Indeed, for a fixed $x$ the map $y\mapsto y\circ\psi_x$ is linear, and every $e(u_1,\dots,u_j)$ is a combination of the vectors of the list for $j$; so every $e(u_1,\dots,u_j,x)$ is a combination of the vectors that were formed.

Let $s$ be the linear form on $k^M$ that adds the entries of a vector.
Then $T[u]=s(e(u))$ for every coordinate $u$.
So $T=0$ if and only if $s$ vanishes on $V_D$, that is, on the vectors of the list for $j=D$.
If $s(e(u))\ne0$ for a coordinate $u$ of this list, then $u$ is a witness.

The space $V_j$ has dimension at most $M$, so at most $Mm$ vectors of length $M$ are formed at each step, and the elimination costs $O(M^3m)$ operations.
There are $D$ steps.
The array of all $m^D$ coefficients is never formed, and this holds also when $M$ is larger than $m$.
\end{proof}

\begin{theorem}\label{app:PG:linear}
Let $k$ be a field, and let $F=\sum_{a=1}^{N}\prod_{B\in\pi_a}f_{a,B}$ be a sum of $N$ explicit partition products over $k$ on $d$ groups of alphabet at most $m\ge2$, with all scopes of size at most $h$.
Let $\ell\ge2$.
Assume that every block with more than one group that occurs in the list has size at least $\ell$, and that any two distinct blocks with more than one group, taken from the entire list, meet in at most one group.
Then there is a deterministic zero test with witness, returning a coefficient of the original input, that uses
\begin{equation}\label{eq:PG:linear-time}
(N+2)^{O(1+d/\ell)}\,(d+2)^{O(1+d/\ell)}\,m^{\max(h,1)}
\end{equation}
operations in $k$.
The constants in the exponents are absolute.
Moreover the following hold.
\begin{enumerate}[label=(\roman*)]
\item Let $k=\F_p$ for a fixed prime $p$, let $h\le(1-\eta)d$ for a fixed $\eta>0$, and let $\ell=\ell(d)\to\infty$.
Together with \cref{src:10.1:cor1}, the test has time
\[
(N+2)^{o(d)}\,\poly(d,\log(2m))\,m^{(1-\epsilon)d},
\]
where $\epsilon$ is the fixed saving of \cref{src:10.1:cor1}, for which one may take $\eta/2$.
The term exponent is sublinear for every alphabet.
\item If $\ell/\log d\to\infty$, the bound \eqref{eq:PG:linear-time} alone is $(N+2)^{o(d)}\,\poly(d)\,m^{h+o(d)}$ for $h\ge1$, and no fallback is needed.
\end{enumerate}
\end{theorem}

The same block may occur in any number of products and in different patterns.
The hypothesis concerns the set of blocks that occur, and it does not restrict the number of patterns.
For the bound \eqref{eq:PG:linear-time} itself no finite field, no extension of the field and no family of probes is needed.

\begin{proof}
We run the span recursion of \cref{app:PG:recursion}, over the field $k$, with the following choices.
The designated family $\mathcal L$ consists of all blocks of the list that have more than one group; they are original scopes of size at least $\ell$.
We take $\sigma=1$, so that the dense cutoff applies only to the empty domain, on which the tensor is a scalar.
The terminal test is the test of \cref{app:PG:prefix}.

\smallskip\noindent
Step 1: pieces are single groups.
Consider an invocation on a nonempty domain $U$ and a designated scope $B$ that it processes.
By \cref{app:PG:lem-shape}(ii) every scope $C$ of the invocation is an original scope.
If $C\ne B$, then $\abs{C\cap B}\le1$: this is the hypothesis if $C$ has more than one group, and it is trivial otherwise.
In particular no scope of the invocation properly contains $B$.
Let a product of the invocation not have $B$ as a block.
Every group of $B$ lies in one block $C$ of its pattern, and $C\cap B$ is this group alone.
So the restriction of the product at a coordinate of $U\setminus B$ is a scalar times a singleton product on $B$, and by \cref{app:PG:lem-exact}(iii) the stored expression of each new factor on $B$ is a sum of at most $N^2$ singleton products on $B$.

\smallskip\noindent
Step 2: the expanded list.
By \cref{app:PG:lem-expanded}(iii) the partition of an expanded product consists of the blocks of a pattern of the invocation that are not designated, which are single groups, and of pieces of designated blocks, which are single groups by Step 1.
So the expanded list is a list of singleton products on $U$.
It has at most $N^{1+2D/\ell}$ members by \cref{app:PG:lem-expanded}(ii), and \cref{app:PG:prefix} tests it.

\smallskip\noindent
Step 3: correctness.
Every query is an invocation on a smaller domain, and its list consists of whole blocks of products of the invocation, so the hypotheses of the theorem hold for it.
By induction on the number of groups of the domain, every invocation is a correct zero test with witness for its tensor: on the empty domain the tensor is a scalar, and otherwise \cref{app:PG:lem-exact}(i), \cref{app:PG:lem-expanded}(i) and \cref{app:PG:prefix} apply as in Step 4 of the proof of \cref{app:PG:span}.

\smallskip\noindent
Step 4: the cost.
By \cref{app:PG:lem-count}(i) there are at most $(Nd+1)^{1+d/\ell}$ invocations.
By \cref{app:PG:lem-count}(ii) an invocation uses at most $\poly(N,d)\,m^h+O(d\,N^{1+2d/\ell})$ operations apart from its queries and its terminal test; no table of the recursion is larger than the largest table of the input.
By \cref{app:PG:prefix} the terminal test uses $\poly(N^{1+2d/\ell},d)\,m$ operations.
The product of the number of invocations and of the cost of one invocation is \eqref{eq:PG:linear-time}.

\smallskip\noindent
Step 5: the two consequences.
For (i), let $\gamma$ be the constant of \cref{src:10.1:cor1}.
If $N\le d^{\gamma}$, we use \cref{src:10.1:cor1}(i).
Otherwise $d<N^{1/\gamma}$ and $d+2\le(N+2)^{1+1/\gamma}$, so the factor $(d+2)^{O(1+d/\ell)}$ in \eqref{eq:PG:linear-time} is at most $(N+2)^{O(1+d/\ell)}$, with $1+d/\ell=o(d)$; and $m^{\max(h,1)}=m^h\le m^{(1-\eta)d}$ as soon as $d\ge1$.
For (ii), $(d+2)^{O(1+d/\ell)}=\poly(d)\,2^{o(d)}\le\poly(d)\,m^{o(d)}$ when $\ell/\log d\to\infty$.
\end{proof}

The proof uses the bound on the intersections at one place.
If distinct blocks meet in many groups, the restricted products of Step 1 are no longer singleton products.
The theorem does not extend to that case without a new factor in the term exponent, and it does not apply to the Walsh bipartitions of \cref{src:10.4:prop2}.

\begin{example}\label{app:PG:ex-plane}
Let $q$ be a prime power, let $d=q^2$, and index the groups by the points of the affine plane over the field with $q$ elements.
The plane has $q+1$ classes of parallel lines, and each class partitions the points into $q$ lines of $q$ points.
Take any list of partition products whose patterns arise from these $q+1$ partitions by replacing some of the lines by the single points on them.
Two distinct lines meet in at most one point.
So \cref{app:PG:linear} applies with $h=\ell=q$, and the bound \eqref{eq:PG:linear-time} is $(N+d)^{O(\sqrt d)}\,m^{\sqrt d}$.
The field of the coefficients has nothing to do with the field of the plane, and the number of patterns may grow with $d$.
The argument gives nothing for arbitrary scopes of the same sizes.
\end{example}

\subsubsection{Overlaps that grow}
\label{sec:app:PG:growing}

In \cref{app:PG:span} the bound $b$ on the overlaps is a constant.
The next theorem lets $b$ grow together with $\ell$.
The terminal test is then the test of \cref{src:10.6:thm1} for a growing threshold, and that test has a condition on the number of distinct patterns of its input.
So the proof must control the number of patterns of the expanded list, and not only the number of its products.
The expanded list may have $N^{1+2d/\ell}$ products.
Its patterns are far fewer: by \cref{app:PG:lem-expanded}(iv) the pattern of an expanded product is determined by a choice among the $K$ supplied patterns for each designated block, whatever the tables, the pivots and the coefficients are.

\begin{theorem}\label{app:PG:growing}
Fix a prime $p$ and constants $0<\eta,\delta<1$.
Let $F$ be a sum of $N$ explicit partition products over $\F_p$, with $K$ distinct patterns, on $d$ groups of alphabet at most $m\ge2$, and let all original scopes have size at most $h\le(1-\eta)d$.
Let integers $1\le b<\ell\le d$ be given; both may grow.
Let a family $\mathcal L$ of designated original scopes be supplied, each of size at least $\ell$, such that
\begin{enumerate}[label=(\arabic*)]
\item for every $B\in\mathcal L$ and every original scope $C\ne B$, $\abs{B\cap C}\le b$, and
\item in every original pattern the blocks that belong to $\mathcal L$ or have size at most $b$ cover at least $\delta d$ groups.
\end{enumerate}
There are constants $c,\epsilon>0$ depending only on $p$, $\eta$, $\delta$ such that, if $b\log_2(K+2)\le c\ell$, a deterministic zero test with witness, returning a coefficient of the original input, runs in time
\begin{equation}\label{eq:PG:growing-time}
(N+d+2)^{O_{p,\eta,\delta}((1+b)(1+d/\ell))}\,\poly(\log(2m))\,m^{(1-\epsilon)d}.
\end{equation}
Moreover the following hold.
\begin{enumerate}[label=(\roman*)]
\item If $b/\ell\to0$, the term exponent is $o(d)$, with a factor polynomial in the degree, by the fallback of \cref{src:10.1:cor1} for a small number of terms.
\item If the stronger condition $b\log_2(N+2)\le c\ell$ holds, the exponent $(1+b)(1+d/\ell)$ in \eqref{eq:PG:growing-time} can be replaced by $1+d/\ell$, also when $b$ grows; so $\ell\to\infty$ suffices for a sublinear term exponent.
\end{enumerate}
\end{theorem}

Large scopes that are not designated may meet each other in any way.
The gain over \cref{app:PG:span} lies in the count of the patterns.
It is not claimed that the expansion has polynomially many products.
The Walsh bipartitions have overlaps comparable to the sizes of their blocks, so the theorem does not apply to them.

\begin{proof}
Put $\tau=\min(\eta,\delta)/4$.
Let $c_0$, $C_0$ and $\epsilon_0$ be the constants $c$, $C$ and $\epsilon$ of \cref{src:10.6:thm1} for the prime $p$ and for the margins $\eta/2$ and $\delta/2$ in place of $\eta$ and $\delta$.
We run the span recursion of \cref{app:PG:recursion} with the family $\mathcal L$, with $\sigma=\tau$, and with the test of \cref{src:10.6:thm1} as the terminal test, in the way described in Step 3.
Consider an invocation above the cutoff, with a domain $U$ of $D>(1-\tau)d$ groups.

\smallskip\noindent
Step 1: the expanded list.
As in Step 1 of the proof of \cref{app:PG:span}, hypothesis (1) and \cref{app:PG:lem-shape}(ii) show that all pieces of a designated scope have size at most $b$.
As in Step 2 of that proof, hypothesis (2) shows that in every expanded product the blocks of size at most $b$ cover at least $\delta d-(d-D)$ groups.
Here $d-D<\tau d\le\delta d/4$, so
\[
\delta d-(d-D)\ge\tfrac34\,\delta d\ge(\delta/2)\,D .
\]
The scopes of the expanded list are original scopes or pieces of original scopes, so their size is at most $h$, and
\[
\frac hD\le\frac{1-\eta}{1-\eta/4}\le1-\frac\eta2 .
\]
By \cref{app:PG:lem-expanded}(ii) and (iv) the expanded list has at most $M$ products and at most $K'$ distinct patterns, where
\begin{equation}\label{eq:PG:counts}
M\le(N+2)^{1+2d/\ell},\qquad K'\le(K+2)^{1+d/\ell}.
\end{equation}
The second number counts patterns, and not products.

\smallskip\noindent
Step 2: the condition on the patterns.
From \eqref{eq:PG:counts} we get $K'+2\le(K+2)^{2+d/\ell}$.
With $b\log_2(K+2)\le c\ell$, $\ell\le d$ and $D\ge3d/4$,
\[
b\log_2(K'+2)\le\Bigl(2+\frac d\ell\Bigr)b\log_2(K+2)\le\Bigl(2+\frac d\ell\Bigr)c\,\ell\le3cd\le4cD .
\]
Moreover $b\le c\ell\le cd\le(4c/3)D$, because $\log_2(K+2)\ge1$.
We choose $c\le c_0/(4C_0+2)$.
Then
\[
C_0\log_2(K'+2)+1\le\Bigl(4cC_0+\frac{4c}{3}\Bigr)\frac Db\le\frac{c_0D}{b} .
\]

\smallskip\noindent
Step 3: the terminal test.
Put $s=\floor{c_0D/b}$.
By Step 2, $s\ge C_0\log_2(K'+2)$ and $s\ge1$, and $bs\le c_0D$.
So the expanded list, on its $D$ groups and with the threshold $b$, satisfies \eqref{eq:S15b:mass-s} and, by Step 1, the other hypotheses of \cref{src:10.6:thm1} for the margins $\eta/2$ and $\delta/2$.
That theorem gives a zero test with witness for the expanded list in time
\[
(M+2)^{O(1+D/s)}\,\poly(D,\log(2m))\,m^{(1-\epsilon_0)D} .
\]
Since $c_0D/b\ge1$ we have $s\ge c_0D/(2b)$, hence $D/s\le2b/c_0$, and with \eqref{eq:PG:counts}
\[
(M+2)^{O(1+D/s)}=(N+2)^{O((1+b)(1+d/\ell))} .
\]

\smallskip\noindent
Step 4: correctness and cost.
Correctness follows as in Step 4 of the proof of \cref{app:PG:span}, by induction on the domain, from \cref{app:PG:lem-exact,app:PG:lem-expanded}.
By \cref{app:PG:lem-count} there are at most $(Nd+1)^{1+d/\ell}\le(N+d+2)^{2(1+d/\ell)}$ invocations, and one invocation costs at most
\[
(N+d+2)^{O((1+b)(1+d/\ell))}\,\poly(\log(2m))\,\bigl(m^h+m^{(1-\tau)d}+m^{(1-\epsilon_0)d}\bigr)
\]
apart from its queries.
This gives \eqref{eq:PG:growing-time} with $\epsilon=\min(\tau,\epsilon_0)$, since $h\le(1-\eta)d$ and $\tau<\eta$.

\smallskip\noindent
Step 5: the two consequences.
For (i), let $\gamma$ be the constant of \cref{src:10.1:cor1}.
For $N\le d^{\gamma}$ we use \cref{src:10.1:cor1}(i).
Otherwise $N+d+2\le(N+2)^{1+1/\gamma}$, and the exponent of $N+2$ is $O((1+b)(1+d/\ell))$.
If $b/\ell\to0$, then $\ell\to\infty$, and
\[
(1+b)\Bigl(1+\frac d\ell\Bigr)=1+b+\frac d\ell+\frac{bd}{\ell}=o(d),
\]
because $b\le\ell\cdot o(1)\le d\cdot o(1)$.

For (ii), suppose that $b\log_2(N+2)\le c\ell$.
From \eqref{eq:PG:counts}, $M+2\le(N+2)^{2+2d/\ell}$, so
\[
b\log_2(M+2)\le\Bigl(2+\frac{2d}{\ell}\Bigr)c\,\ell\le4cd\le\frac{16c}{3}\,D .
\]
After decreasing $c$, this is the condition of \cref{src:10.6:thm1}(ii) for the expanded list, and the term exponent of the terminal test is a constant.
Then $(M+2)^{O(1)}=(N+2)^{O(1+d/\ell)}$, and the count of Step 4 gives the exponent $O(1+d/\ell)$.
\end{proof}

\begin{remark}\label{app:PG:rem-growing}
\Cref{src:10.7:thm1} contains \cref{app:PG:growing}.
Under hypothesis (1), every partition $\pi$ that does not have the designated scope $B$ as a block cuts $B$ into pieces of size at most $b$, so the yield \eqref{eq:S15b:yield} is $y(B)=\abs{B}$.
Every supplied designated scope then belongs to the designated family of \cref{src:10.7:def1}, and hypothesis (2) gives $Y(\pi)\ge\delta d$ for the score \eqref{eq:S15b:score}.
The proof above is the proof of \cref{src:10.7:thm1} in the case in which all pieces are small.
\end{remark}

\subsubsection{Scopes close to templates}
\label{sec:app:PG:rounding}

Hypothesis (1) of the last two theorems fails as soon as two distinct designated scopes are nearly equal, because they then share almost all their groups.
The next theorem treats lists in which the large blocks are close to members of a family of template scopes with bounded overlaps.
A block and its template may differ on a few groups, and the set of these groups may change from pattern to pattern.
Each product is rewritten as a sum of products in which every marked block is replaced by its template.
The price is one new product for each assignment of labels to the groups on which the blocks of this pattern differ from their templates.
It is paid for each pattern separately, so the union of these sets of groups over all patterns may be large, and may even be the set of all groups.

Fix a prime $p$ and constants $0<\eta,\delta<1$.
The input is a sum $F$ of $N$ explicit partition products over $\F_p$, with at most $K$ distinct patterns, on $d$ groups of alphabet at most $m\ge2$, and all original scopes have size at most $(1-\eta)d$.
Let integers $1\le b<\ell\le d$ be given, and let $\mathcal L$ be a family of sets of groups, the templates, each of size at least $\ell$ and at most $(1-\eta)d$.
In each pattern $\pi$ some blocks are marked, and each marked block $B$ is assigned a template $C_B\in\mathcal L$, in such a way that the templates assigned within one pattern are pairwise disjoint.
The marks and the assignments are part of the promise.
They are fixed for each pattern, and they may differ in an arbitrary way from one pattern to another.
Put
\[
Z_\pi=\bigcup_{B\text{ marked in }\pi}\bigl(B\,\triangle\,C_B\bigr),\qquad e=\max_\pi\abs{Z_\pi},
\]
where $\triangle$ is the symmetric difference.
We call $Z_\pi$ the disagreement set of $\pi$.

\begin{lemma}\label{app:PG:rounding-identity}
Let $\prod_{B\in\pi}f_B$ be a partition product over a field, with marked blocks and templates as above, and write $Z=Z_\pi$.
For a coordinate $z$ of $Z$ define the following tables.
\begin{enumerate}[label=(\alph*)]
\item For a marked block $B$, the table $\widetilde f_{B,z}$ on the template $C_B$ with the entries
\[
\widetilde f_{B,z}[x]=f_B\bigl[(x_{B\setminus Z},\,z_{B\cap Z})\bigr]\prod_{i\in C_B\cap Z}\mathbf 1[x_i=z_i] .
\]
\item For a block $D$ that is not marked, the restriction of $f_D$ at $z_{D\cap Z}$, which is a table on $D\setminus Z$, or a scalar if $D\subseteq Z$.
\item For every group $i\in Z$ that lies in no assigned template, the table on $\{i\}$ that is $1$ at the label $z_i$ and $0$ at the other labels.
\end{enumerate}
Then the following hold.
\begin{enumerate}[label=(\roman*)]
\item The sets $C_B$ for the marked blocks $B$, the nonempty sets $D\setminus Z$ for the blocks $D$ that are not marked, and the sets $\{i\}$ of (c) are pairwise disjoint and cover all groups.
The partition that they form depends only on $\pi$, on the marks and on the assignment; it depends neither on $z$ nor on the tables.
\item The product $\prod_{B\in\pi}f_B$ is equal, at every coordinate, to the sum over all coordinates $z$ of $Z$ of the product of the tables (a), (b) and (c).
\end{enumerate}
\end{lemma}

\begin{proof}
The table in (a) is well defined: $B\setminus C_B\subseteq Z$, so $B\setminus Z\subseteq C_B$, and a coordinate $x$ of $C_B$ has labels on $B\setminus Z$.

(i) The assigned templates are pairwise disjoint by assumption.
Let $D$ be a block that is not marked and let $B$ be a marked block.
A group of $C_B\cap D$ does not lie in $B$, because $B$ and $D$ are distinct blocks of $\pi$; so it lies in $C_B\setminus B\subseteq Z$.
Hence $D\setminus Z$ is disjoint from $C_B$.
The sets $D\setminus Z$ for different $D$ are disjoint, and the sets of (c) lie in $Z$ and outside the templates.
To see that every group $i$ is covered, suppose that $i$ lies in no assigned template.
If $i\in Z$, it is covered by (c).
If $i\notin Z$, the block of $\pi$ that contains $i$ is not a marked block $B$, since then $i\in B\setminus Z\subseteq C_B$; so $i\in D\setminus Z$ for a block $D$ that is not marked.
The sets depend only on $\pi$, the marks and the assignment.

(ii) Fix a coordinate $u$ of all groups.
Every group of $Z$ lies in an assigned template or is covered by (c).
So the product of the tables for $z$ contains, for every $i\in Z$, the factor $\mathbf 1[u_i=z_i]$, either inside a table of (a) or as a table of (c).
It therefore vanishes at $u$ unless $z=u_Z$.
For $z=u_Z$ the table (a) of a marked block $B$ has the entry $f_B[(u_{B\setminus Z},u_{B\cap Z})]=f_B[u_B]$ at $u$, the table (b) of a block $D$ has the entry $f_D[u_D]$, and the tables (c) have the entry $1$.
The product of these entries is the entry of $\prod_Bf_B$ at $u$.
\end{proof}

We call the partition of (i) the rounded pattern of $\pi$.
Assume now the following three properties.
\begin{enumerate}[label=(\arabic*)]
\item Two distinct templates meet in at most $b$ groups.
\item For every template $C\in\mathcal L$, every pattern $\pi$ and every block $D$ of $\pi$ that is not marked, $\abs{(D\setminus Z_\pi)\cap C}\le b$, unless $D\setminus Z_\pi=C$.
\item In every pattern the marked blocks and the blocks of size at most $b$ together cover at least $\delta d$ groups.
\end{enumerate}
The blocks that are not marked are otherwise arbitrary.
Distinct marked blocks of different patterns may be nearly equal, so they need not satisfy hypothesis (1) of \cref{app:PG:growing}.
Write
\[
a=(1+b)\Bigl(1+\frac d\ell\Bigr).
\]

\begin{theorem}\label{app:PG:rounding}
In the situation just described there are constants $c,c',\epsilon>0$, depending only on $p$, $\eta$ and $\delta$, such that whenever $b\log_2(K+2)\le c\ell$ and $ae\le c'd$, a deterministic zero test with witness, returning a coefficient of the original input, runs in time
\begin{equation}\label{eq:PG:rounding-time}
(N+d+2)^{O_{p,\eta,\delta}(a)}\,\poly(\log(2m))\,m^{(1-\epsilon)d}.
\end{equation}
Moreover the following hold.
\begin{enumerate}[label=(\roman*)]
\item If $b/\ell\to0$ and $ae=o(d)$, the exponent of $N$ is $o(d)$, with a factor polynomial in the degree, by the fallback of \cref{src:10.1:cor1}.
\item If the stronger condition $b\log_2(Nm^e+2)\le c\ell$ holds, then $a$ may be replaced by $1+d/\ell$ in \eqref{eq:PG:rounding-time} and in the condition $ae\le c'd$.
\end{enumerate}
\end{theorem}

The theorem does not say how templates can be found for an arbitrary input.

\begin{proof}
We apply \cref{app:PG:rounding-identity} to every product of the input, with the disagreement set of its pattern.
A product with pattern $\pi$ is replaced by $m^{\abs{Z_\pi}}\le m^e$ products, one for each coordinate $z$ of $Z_\pi$.
The result is a list of $N'\le Nm^e$ explicit partition products, which we call the rounded list.
By part (ii) of the lemma its sum is equal to $F$ at every coordinate.
This is an identity, and it does not use that $F$ is zero.
By part (i) all products that come from products with the pattern $\pi$ have the rounded pattern of $\pi$, so the rounded list has at most $K$ distinct patterns.

We check the hypotheses of \cref{app:PG:growing} for the rounded list, with the same $b$ and $\ell$.
Its designated family consists of the members of $\mathcal L$ that occur as scopes of the rounded list.
They have size at least $\ell$.
The scopes of the rounded list are templates, sets $D\setminus Z_\pi$ and single groups, so they have size at most $(1-\eta)d$.

For hypothesis (1), let $C$ be a designated scope and let $E\ne C$ be a scope of the rounded list.
If $E$ is a template, $\abs{C\cap E}\le b$ by property (1).
If $E=D\setminus Z_\pi$ for a block $D$ that is not marked, $\abs{C\cap E}\le b$ by property (2), since $E\ne C$.
If $E$ is a single group, $\abs{C\cap E}\le1\le b$.

For hypothesis (2), fix a pattern $\pi$ and let $Y_\pi$ be the set of groups that lie in marked blocks or in blocks of size at most $b$; by property (3) it has at least $\delta d$ elements.
A group of $Y_\pi\setminus Z_\pi$ that lies in a marked block $B$ lies in $B\setminus Z_\pi\subseteq C_B$, a designated scope of the rounded pattern.
A group of $Y_\pi\setminus Z_\pi$ that lies in a block $D$ of size at most $b$ which is not marked lies in the block $D\setminus Z_\pi$ of the rounded pattern, of size at most $b$.
A group of $Z_\pi$ lies in a template or in a block $\{i\}$ of the rounded pattern.
So the blocks of the rounded pattern that are designated or have size at most $b$ cover at least
\[
\abs{Y_\pi\setminus Z_\pi}+\abs{Z_\pi}\ge\abs{Y_\pi}\ge\delta d
\]
groups.

Let $c$, $\epsilon_1$ and $C_1$ be the constants of \cref{app:PG:growing}, where $C_1$ is the constant in the exponent of \eqref{eq:PG:growing-time}.
If $b\log_2(K+2)\le c\ell$, that theorem tests the rounded list in time at most
\[
(Nm^e+d+2)^{C_1a}\,\poly(\log(2m))\,m^{(1-\epsilon_1)d}\le(N+d+2)^{C_1a}\,\poly(\log(2m))\,m^{(1-\epsilon_1)d+C_1ae} .
\]
Writing the tables of the rounded list costs at most $\poly(N,d)\,m^{(1-\eta)d+e}$ operations, since there are at most $Nm^e$ products, each with at most $d$ tables of at most $m^{(1-\eta)d}$ entries.
We choose $c'=\min(\epsilon_1/(2C_1),\eta/2)$.
If $ae\le c'd$, then $C_1ae\le\epsilon_1d/2$ and $e\le ae\le\eta d/2$, and both costs are within \eqref{eq:PG:rounding-time} with $\epsilon=\min(\epsilon_1,\eta)/2$.
A witness returned for the rounded list is a nonzero coefficient of $F$, because the two sums agree at every coordinate.

For (ii), the condition gives $b\log_2(N'+2)\le c\ell$, which is the stronger condition of \cref{app:PG:growing}(ii) for the rounded list.
Its time is then $(Nm^e+d+2)^{O(1+d/\ell)}\poly(\log(2m))\,m^{(1-\epsilon_1)d}$, and the argument above applies with $1+d/\ell$ in place of $a$.

For (i), we have $\ell\le d$ and $b\ge1$, so
\[
\frac ad=(1+b)\Bigl(\frac1d+\frac1\ell\Bigr)\le\frac{4b}{\ell}\to0 .
\]
For $N\le d^{\gamma}$, with the constant $\gamma$ of \cref{src:10.1:cor1}, we use that corollary directly, and otherwise $N+d+2\le(N+2)^{1+1/\gamma}$.
\end{proof}

\subsubsection{Two levels of designated scopes}
\label{sec:app:PG:twolevel}

In \cref{app:PG:span} every piece of a designated scope has to be small.
Suppose instead that the pieces are large again, but that these pieces have bounded overlaps with all scopes that can stand next to them after the first fragmentation.
Then the expanded list satisfies the hypotheses of \cref{app:PG:span}, and one can apply that theorem to it.
We state the hypotheses once.
They are used again in \cref{app:PG:twolevel}.

\begin{definition}\label{app:PG:def-twolevel}
Fix a prime $p$, constants $0<\eta<1$ and $0<\delta\le1$, and an integer $b\ge1$.
Let $F$ be a sum of $N$ explicit partition products over $\F_p$ on $d$ groups of alphabet at most $m\ge2$, with all original scopes of size at most $h\le(1-\eta)d$, and let $\mathcal S$ be the set of all original scopes.
A two-level structure consists of a family $\mathcal L_1\subseteq\mathcal S$ of outer scopes, each of size at least $\ell_1>b$, and of a family $\mathcal L_2$ of sets of groups, the inner scopes, each of size at least $\ell_2>b$, with $\mathcal L_1\cap\mathcal L_2=\emptyset$.
Let
\[
\mathcal R=(\mathcal S\setminus\mathcal L_1)\ \cup\ \bigl\{B\cap C:\ B\in\mathcal L_1,\ C\in\mathcal S,\ C\ne B,\ B\cap C\ne\emptyset\bigr\}
\]
be the family of the scopes that can occur after the outer scopes have been fragmented.
We require the following.
\begin{enumerate}[label=(\arabic*)]
\item Every nonempty intersection $B\cap C$ with $B\in\mathcal L_1$, $C\in\mathcal S$ and $C\ne B$ belongs to $\mathcal L_2$ or has size at most $b$.
\item Every $J\in\mathcal L_2\cap\mathcal R$ and every $E\in\mathcal R$ with $E\ne J$ satisfy $\abs{J\cap E}\le b$.
\item In every original product, the blocks that belong to $\mathcal L_1\cup\mathcal L_2$ or have size at most $b$ cover at least $\delta d$ groups.
\end{enumerate}
\end{definition}

No condition is imposed on the overlap of two scopes that are neither outer nor inner.
The intersections of distinct outer scopes may grow without bound, since they may be inner scopes.
Inner scopes may overlap each other, in at most $b$ groups.

\begin{proposition}\label{app:PG:twolevel-product}
Under the hypotheses of \cref{app:PG:def-twolevel}, for all sufficiently large $d$, there is a deterministic zero test with witness, returning a coefficient of the original input, in time
\begin{equation}\label{eq:PG:twolevel-product}
(N+2)^{O((1+d/\ell_1)(1+d/\ell_2))}\,(d+2)^{O((1+d/\ell_1)(1+d/\ell_2))}\,\poly(\log(2m))\,m^{(1-\epsilon)d},
\end{equation}
where the constants in the exponents and $\epsilon>0$ depend only on $p$, $b$, $\delta$ and $\eta$.
If $(1+d/\ell_1)(1+d/\ell_2)=o(d)$, the term exponent is $o(d)$ with a factor polynomial in the degree, by the fallback of \cref{src:10.1:cor1}.
\end{proposition}

\begin{proof}
Put $\tau=\min(\delta,\eta)/4$.
We run the span recursion of \cref{app:PG:recursion} with the designated family $\mathcal L_1$ and with $\sigma=\tau$.
The terminal test is the test of \cref{app:PG:span}, applied to the expanded list as described in Step 3.
Consider an invocation above the cutoff, with a domain $U$ of $D>(1-\tau)d$ groups.

\smallskip\noindent
Step 1: the scopes of the expanded list lie in $\mathcal R$.
By \cref{app:PG:lem-shape}(ii) every scope of the invocation is an original scope.
Let $B$ be an outer scope that the invocation processes and let $C\ne B$ be a scope of the invocation that meets $B$.
By condition (1) the piece $C\cap B$ belongs to $\mathcal L_2$ or has size at most $b$.
In both cases it is different from $B$, because $B\notin\mathcal L_2$ and $\abs{B}>b$.
By \cref{app:PG:lem-expanded}(iii) the scopes of the expanded list are blocks of patterns of the invocation that are not outer, which lie in $\mathcal S\setminus\mathcal L_1$, and pieces $C\cap B$ of this kind.
All of them lie in $\mathcal R$, and their size is at most $h$.

\smallskip\noindent
Step 2: mass and relative size.
Let a product of the invocation have the pattern $\pi|_U$, and let $B_1,\dots,B_n$ be the outer scopes of \cref{app:PG:lem-shape}.
By condition (3) the blocks of $\pi$ that belong to $\mathcal L_1\cup\mathcal L_2$ or have size at most $b$ cover at least $\delta d$ groups, and $B_1,\dots,B_n$ cover $d-D<\tau d$ of them.
In an expanded product that comes from this product, the blocks of $\pi|_U$ that are inner or of size at most $b$ are kept, and by Step 1 every outer block of $\pi|_U$ is replaced by pieces that are inner or of size at most $b$ and that partition it.
So in every expanded product the blocks that belong to $\mathcal L_2$ or have size at most $b$ cover at least
\[
\delta d-(d-D)\ge\tfrac34\,\delta d\ge(\delta/2)\,D
\]
groups.
Moreover $h/D\le(1-\eta)/(1-\tau)\le1-\eta/2$.

\smallskip\noindent
Step 3: the terminal test.
By \cref{app:PG:lem-expanded}(ii) the expanded list has at most $M\le(N+2)^{1+2d/\ell_1}$ products.
We regard it as an input on its $D$ groups, with the designated family of those members of $\mathcal L_2\cap\mathcal R$ that occur among its scopes; they have size at least $\ell_2>b$.
By Step 1 every scope $E$ of the expanded list lies in $\mathcal R$, so condition (2) says that a designated scope $J$ meets every scope $E\ne J$ of the list in at most $b$ groups.
This is hypothesis (1) of \cref{app:PG:span}.
Step 2 gives its hypothesis (2) with $\delta/2$, and the bound on the scopes with $\eta/2$.
For $D$ large enough, which holds when $d$ is large enough, \cref{app:PG:span} therefore tests the expanded list in time
\[
(M+2)^{O(1+D/\ell_2)}\,(D+2)^{O(1+D/\ell_2)}\,\poly(\log(2m))\,m^{(1-\xi)D}
\]
for a fixed $\xi>0$, and it returns a coefficient of the expanded list.

\smallskip\noindent
Step 4: correctness and cost.
Correctness follows by induction on the domain as in Step 4 of the proof of \cref{app:PG:span}: the queries are on smaller domains, the projections that pass their checks and the expansion preserve the tensor, and the dense cutoff and the terminal test return coefficients of the tensor.
By \cref{app:PG:lem-count} there are at most $(Nd+1)^{1+d/\ell_1}$ invocations, and apart from the terminal test each of them costs at most $\poly(N,d)\,(m^h+m^{(1-\tau)d})+O(dM)$ operations.
With $M+2\le(N+2)^{2+2d/\ell_1}$ the cost of the terminal test is at most
\[
(N+2)^{O((1+d/\ell_1)(1+d/\ell_2))}\,(d+2)^{O(1+d/\ell_2)}\,\poly(\log(2m))\,m^{(1-\xi)d} .
\]
Multiplying by the number of invocations gives \eqref{eq:PG:twolevel-product} for every fixed $\epsilon\le\min(\eta,\tau,\xi)$.

If the exponent $(1+d/\ell_1)(1+d/\ell_2)$ is $o(d)$, we argue as before: for $N>d^{\gamma}$ the power of $d+2$ is absorbed into a power of $N+2$ with an exponent of the same order, and for $N\le d^{\gamma}$ we use \cref{src:10.1:cor1}(i).
\end{proof}

\begin{example}\label{app:PG:ex-cells}
Let $q$ be a prime power.
Take the $q^2$ points of an affine plane of order $q$, and replace every point by a cell of $q^2$ groups, so that $d=q^4$.
For each of the $q+1$ classes of parallel lines, take the partition of the groups into the $q$ unions of the cells of one line of the class.
The blocks of these partitions are the outer scopes, of size $\ell_1=q^3$, and the cells are the inner scopes, of size $\ell_2=q^2$.
Two distinct outer scopes are disjoint or meet in one cell, two distinct cells are disjoint, and every block is outer.
So the conditions of \cref{app:PG:def-twolevel} hold for every $b<q^2$, with $\delta=1$ and $\mathcal R=\mathcal L_2$.
The exponent of \eqref{eq:PG:twolevel-product} is of order $(1+q)(1+q^2)=O(q^3)=o(d)$.
In this example the cells are common to all the partitions.
If every cell is treated as a single group of the alphabet $m^{q^2}$, the blocks become the lines of the plane, and \cref{app:PG:linear} applies as in \cref{app:PG:ex-plane}.
So the example illustrates the hypotheses, and it does not separate the proposition from earlier methods.
The proposition itself permits inner scopes that overlap, further scopes that are neither outer nor inner, and mixed partitions.
It does not say that an arbitrary admissible input has such a structure.
\end{example}

The exponent in \eqref{eq:PG:twolevel-product} is a product because the inner recursion is applied to an explicit list that has already been expanded once.
\Cref{app:PG:twolevel} replaces the product by the sum $1+d/\ell_1+d/\ell_2$.
It uses the algorithm of the next subsection, which does not expand the list between the two levels.

\subsection{The fragmentation algorithm on shared coefficient DAGs}
\label{app:PG:dag}

The recursion of \cref{sec:app:PG:lists} fragments every designated scope once.
The pieces can be fragmented again, as in \cref{app:PG:twolevel-product}, but then a list that has been multiplied out is multiplied out a second time, and the exponents of the two levels multiply.
The algorithm of this subsection fragments in several stages and does not multiply out between the stages.
It keeps the tensor as a shared coefficient DAG in the sense of \cref{sec:src:10.5}.
A list of partition products is such a DAG, with a root sum gate over one product gate for each product, and so is a formula, in which no gate feeds two gates.
The replacement of a leaf on $B$ is a sum of products on pieces of $B$, and it is put into the DAG as a gate with scope $B$ in the place of the leaf.
All leaves on $B$ are combinations of the same few checked columns, so the gates that represent these columns are built once and are shared.

One step is still the step of \cref{sec:app:PG:step}, for the arrays $X_B$ and $H_B$ that belong to a leaf scope $B$ of the DAG.
What has to be supplied are representations of its ingredients on a DAG.
There are three operations.
The filter produces a DAG, no larger than the given one, for a combination $\sum_j\lambda_jG_j$ of the complements of the leaves on $B$.
The fragmentation with summed contexts writes a restriction $H_B|_w$ as a sum of products of tables on pieces of $B$, with at most one product for each gate.
The batched substitution, at the end of a stage, puts all stored replacements into the DAG at once.
We define the three operations, prove that they are exact, and show that a stage at most squares the size of the DAG, up to a constant factor.
After that we define the recursion in stages and count its cost.

Let $\Gamma$ be a shared coefficient DAG on a set $U$ of groups, as in \cref{sec:src:10.5}.
Its gates are leaves with explicit tables, sum gates, whose children have the scope of the gate, and product gates, whose children have disjoint scopes that partition the scope of the gate.
The root has the scope $U$, and $T_g$ is the array of a gate $g$.
A child may be joined to a gate by several wires.
We write $S$ for the number of gates and wires of $\Gamma$, where a wire is counted as often as it occurs.

\subsubsection{Parse products, complements and rests}
\label{sec:app:PG:parse}

The arrays $X_B$ and $H_B$ were defined in \cref{sec:app:PG:lists} by collecting the products of a list.
On a DAG the products are not listed.
They are the terms that would appear if all products were multiplied out over all sums.
We define them formally, because the three operations are proved correct by following what they do to these terms.

\begin{lemma}\label{app:PG:lem-parse}
For every gate $g$ of $\Gamma$ define a finite family $\Pi(g)$, the parse products of $g$, by recursion from the leaves to the root.
If $g$ is a leaf, $\Pi(g)$ has one member, whose only factor is $g$.
If $g$ is a sum gate, $\Pi(g)$ is the disjoint union of the families $\Pi(v)$ over the wires $v\to g$, where a child that is joined to $g$ by several wires is taken once for each wire.
If $g$ is a product gate, a member of $\Pi(g)$ is a choice of one member of $\Pi(v)$ for each wire $v\to g$, and its factors are the factors of all the chosen members.
The value of a parse product is the product of the tables of its factors.
\begin{enumerate}[label=(\roman*)]
\item The scopes of the factors of a parse product of $g$ are pairwise disjoint, and their union is $\operatorname{scope}(g)$.
So the nonempty scopes of the factors form a partition of $\operatorname{scope}(g)$, and a leaf with a nonempty scope occurs at most once among the factors.
\item The array $T_g$ is the sum of the values of the parse products of $g$.
\end{enumerate}
\end{lemma}

\begin{proof}
Both claims hold for a leaf.
If $g$ is a sum gate, its children have the scope of $g$ and $T_g=\sum_{v\to g}T_v$, so both claims follow from the claims for the children.
If $g$ is a product gate, the scopes of its children are disjoint and partition $\operatorname{scope}(g)$.
The factors of the member chosen for a child $v$ have disjoint scopes with union $\operatorname{scope}(v)$, which gives (i).
For (ii), $T_g$ is the product of the arrays $T_v$, each $T_v$ is a sum of values by induction, and the distributive law turns the product of these sums into the sum over all choices.
\end{proof}

The parse products of the root are the parse products of $\Gamma$, and we write $\nu(\Gamma)$ for their number.
They are the distributive terms of \cref{sec:src:10.5} and the parse products of \cref{sec:src:10.7.2}.
A sum gate without children has no parse product and computes the zero array.
The parse products are used in the proofs only.
No algorithm below enumerates them, except the last step of the recursion.

Fix a nonempty set $B\subseteq U$ that is the scope of at least one leaf, and let $f_1,\dots,f_r$ be the leaves of $\Gamma$ with scope $B$.
These are distinct gates, and a gate that is used in many places is counted once.
We say that a gate $g$ contains $B$ if $B\subseteq\operatorname{scope}(g)$.
For such a gate let $\Pi_j(g)$ be the family of the parse products of $g$ that have $f_j$ as a factor, and let $\Pi_\varnothing(g)$ be the family of those that have no factor with scope $B$.
By \cref{app:PG:lem-parse}(i) every parse product of $g$ belongs to exactly one of these $r+1$ families.
Put
\[
G_{j,g}=\sum_{P\in\Pi_j(g)}\ \prod_{f}T_f,\qquad
H_{B,g}=\sum_{P\in\Pi_\varnothing(g)}\ \prod_{f}T_f ,
\]
where in the first sum $f$ runs over the factors of $P$ other than $f_j$, in the second over all factors of $P$, and $T_f$ is the table of the leaf $f$.
The array $G_{j,g}$ lives on $\operatorname{scope}(g)\setminus B$ and $H_{B,g}$ on $\operatorname{scope}(g)$.
By \cref{app:PG:lem-parse}(ii),
\begin{equation}\label{eq:PG:gate-split}
T_g=\sum_{j=1}^{r}f_j\otimes G_{j,g}+H_{B,g} .
\end{equation}
For the root we write $G_j$ and $H_B$, and $X_B=\sum_jf_j\otimes G_j$, so that the array of $\Gamma$ is $X_B+H_B$.
We call $G_j$ the complement of the leaf $f_j$ and $H_B$ the rest.
If the leaf $f_j$ is shared, its complement is the sum over all the places in which the leaf is used.

\subsubsection{The exact filter for shared gates}
\label{sec:app:PG:filter}

The first operation produces a DAG for a combination of the complements.
It keeps those parse products that have a factor on $B$, and it puts a scalar in the place of this factor.
The work is done once for each gate, and not once for each path that leads to the gate.

\begin{lemma}\label{app:PG:filter}
Let $B\subseteq U$ be a nonempty leaf scope of $\Gamma$, with the leaves $f_1,\dots,f_r$, and let $\lambda\in k^r$.
Either no parse product of $\Gamma$ has a factor with scope $B$, and then $G_1=\dots=G_r=0$; or there is a shared coefficient DAG $\Gamma_\lambda$ on $U\setminus B$ with the following properties.
\begin{enumerate}[label=(\roman*)]
\item The array of $\Gamma_\lambda$ is $\sum_j\lambda_jG_j$.
\item Every gate of $\Gamma_\lambda$ is of one of two kinds.
It is a gate of $\Gamma$ whose scope is disjoint from $B$, taken over with its table or its wires.
Or it is a gate $g^\lambda$ that belongs to one gate $g$ of $\Gamma$ which contains $B$; then $g^\lambda$ is a leaf, a sum gate or a product gate according to what $g$ is, and $\operatorname{scope}(g^\lambda)=\operatorname{scope}(g)\setminus B$.
Distinct gates of $\Gamma_\lambda$ come from distinct gates of $\Gamma$.
The leaves of the second kind are the scalar leaves $f_j^\lambda$, with the value $\lambda_j$.
\item $\Gamma_\lambda$ has at most $S$ gates and wires.
\item The parse products of $\Gamma_\lambda$ correspond one to one to the parse products of $\Gamma$ that have a factor with scope $B$.
If this factor is $f_j$, the corresponding parse product of $\Gamma_\lambda$ has the scalar leaf $f_j^\lambda$ in its place and the same other factors.
\item $\Gamma_\lambda$ is computed from $\Gamma$ in $\poly(S,d)$ operations, and no table is read or copied.
\end{enumerate}
\end{lemma}

\begin{proof}
We call a gate $g$ that contains $B$ live if $\Pi_j(g)$ is not empty for some $j$.
For the live gates we define $g^\lambda$ by recursion from the leaves to the root, and we show at the same time that the parse products of $g^\lambda$ are the members of $\Pi_1(g),\dots,\Pi_r(g)$ with the factor $f_j$ replaced by $f_j^\lambda$.
We refer to this claim as the correspondence.

Let $g$ be a leaf that contains $B$.
Its only parse product has the single factor $g$.
So $g$ is live if and only if its scope is $B$, that is, $g=f_j$ for some $j$.
We let $f_j^\lambda$ be a leaf with empty scope and the value $\lambda_j$.

Let $g$ be a sum gate that contains $B$.
Its children have the scope of $g$, and $\Pi_j(g)$ is the disjoint union of the $\Pi_j(v)$ over the wires $v\to g$.
So $g$ is live if and only if one of its children is live.
We let $g^\lambda$ be a sum gate with the scope $\operatorname{scope}(g)\setminus B$, with one wire from $v^\lambda$ for each wire $v\to g$ from a live child $v$.
The correspondence for $g$ follows from the correspondence for its live children.

Let $g$ be a product gate that contains $B$.
The scopes of its children are disjoint and $B$ is not empty, so at most one child contains $B$.
If a parse product of $g$ has the factor $f_j$, this factor is a factor of the member chosen for one child $v$, and then $B=\operatorname{scope}(f_j)\subseteq\operatorname{scope}(v)$.
So if no child contains $B$, the gate $g$ is not live.
If the child $v_0$ contains $B$, then $\Pi_j(g)$ consists of the choices in which the member for $v_0$ lies in $\Pi_j(v_0)$, and $g$ is live if and only if $v_0$ is live.
In this case we let $g^\lambda$ be a product gate with the scope $\operatorname{scope}(g)\setminus B$, with one wire from $v_0^\lambda$ and with the wires from the other children of $g$ unchanged.
The other children have scopes disjoint from $B$, and together with $\operatorname{scope}(v_0)\setminus B$ these scopes partition $\operatorname{scope}(g)\setminus B$; so $g^\lambda$ is a legitimate product gate.
A parse product of $g^\lambda$ is a choice of a parse product of $v_0^\lambda$ and of parse products of the other children, and the correspondence for $g$ follows from the correspondence for $v_0$.

If the root is not live, no parse product of $\Gamma$ has a factor with scope $B$, and the complements vanish by their definition.
Otherwise let $\Gamma_\lambda$ consist of the gate that belongs to the root and of all gates that can be reached from it.
The correspondence for the root is (iv).
By \cref{app:PG:lem-parse}(ii) the array of $\Gamma_\lambda$ is the sum of the values of its parse products.
The value of the parse product that corresponds to $P\in\Pi_j(\mathrm{root})$ is $\lambda_j$ times the product of the tables of the factors of $P$ other than $f_j$.
Summing over $P$ and $j$ gives (i).

For (ii), a gate of $\Gamma_\lambda$ is either some $g^\lambda$, or it is reached through one of the unchanged children of a product gate $g^\lambda$.
The unchanged children have scopes disjoint from $B$, and so have all gates below them.
A gate of $\Gamma$ cannot both contain $B$ and be disjoint from $B$.
So the gates of $\Gamma_\lambda$ come from distinct gates of $\Gamma$.
For (iii), every wire into a gate $g^\lambda$ comes from one wire into $g$, and the wires into the unchanged gates are wires of $\Gamma$.
For (v), the construction is one pass through the gates of $\Gamma$, in which only scopes are compared.
\end{proof}

A shared coefficient DAG is evaluated at a coordinate by replacing every leaf by its entry at this coordinate and by evaluating the gates from the leaves to the root.
This takes $O(S)$ operations.
For a coordinate $w$ of $U\setminus B$, the value $G_j(w)$ is the value at $w$ of the DAG $\Gamma_\lambda$ for the $j$-th unit vector $\lambda$.
So the vector $g(w)=(G_1(w),\dots,G_r(w))$ is computed in $O(rS)$ operations.

\subsubsection{The fragmentation with summed contexts}
\label{sec:app:PG:contexts}

The second operation writes the restriction $H_B|_w$ of the rest as a sum of products of tables on pieces of $B$.
It needs that no leaf scope is larger than $B$.

Let $B$ be a nonempty leaf scope of $\Gamma$ that is maximal under inclusion among the nonempty leaf scopes of $\Gamma$.
We call a product gate a splitting gate, or a gate that splits $B$, if it contains $B$ and none of its children contains $B$.
Let $w$ be a coordinate of $U\setminus B$.
For a gate $v$ that does not contain $B$ we write $T_v|_w$ for the restriction of $T_v$ at the labels of $w$ on $\operatorname{scope}(v)\setminus B$.
It is a table on $\operatorname{scope}(v)\cap B$, and it is the scalar $T_v(w)$ if this set is empty.

A splitting gate can be reached from the root along many paths, and each path multiplies its contribution by scalars.
We add these scalars up.
For a wire $v\to u$ between two gates that contain $B$, the multiplier of the wire at $w$ is $1$ if $u$ is a sum gate.
If $u$ is a product gate, it is the product of the scalars $T_{v'}(w)$ over all the other wires $v'\to u$; the gates $v'$ have scopes disjoint from $B$.
The context $c_g(w)$ of a gate $g$ that contains $B$ is defined from the root downwards.
The context of the root is $1$.
For any other gate $g$ that contains $B$,
\[
c_g(w)=\sum_{g\to u}c_u(w)\cdot\bigl(\text{the multiplier of the wire }g\to u\text{ at }w\bigr),
\]
where the sum runs over the wires that leave $g$.
The gates $u$ contain $B$ because they contain $\operatorname{scope}(g)$, and their contexts are computed before the context of $g$.

\begin{lemma}\label{app:PG:contexts}
Let $B\subseteq U$ be a nonempty leaf scope of $\Gamma$ that is maximal under inclusion among the nonempty leaf scopes of $\Gamma$, and let $w$ be a coordinate of $U\setminus B$.
\begin{enumerate}[label=(\roman*)]
\item For every splitting gate $g$, the nonempty sets $\operatorname{scope}(v)\cap B$ over the wires $v\to g$ are proper subsets of $B$, and they partition $B$.
\item The restriction of the rest at $w$ is
\begin{equation}\label{eq:PG:fragment}
H_B|_w=\sum_{g}\ c_g(w)\prod_{v\to g}T_v|_w ,
\end{equation}
where $g$ runs over the splitting gates.
\item The right side of \eqref{eq:PG:fragment} is the array of a shared coefficient DAG $\Phi_w$ on $B$ of the following form.
Its root is a sum gate.
The children of the root are product gates, one for each splitting gate $g$.
The children of the product gate for $g$ are a scalar leaf with the value $c_g(w)\prod T_v(w)$, the product over the wires $v\to g$ with $\operatorname{scope}(v)\cap B=\emptyset$, and one leaf with the table $T_v|_w$ on $\operatorname{scope}(v)\cap B$ for each of the other wires $v\to g$.
The DAG $\Phi_w$ has at most $4S+1$ gates and wires, and it has one parse product for each splitting gate.
\item $\Phi_w$ and all its tables are computed in $O(S^2m^{\abs{B}})$ operations.
\end{enumerate}
\end{lemma}

The idea of the proof is to follow the rest $H_{B,u}$ of \eqref{eq:PG:gate-split} from gate to gate.
At a sum gate the rest is the sum of the rests of the children.
At a product gate with a child that contains $B$, the rest is the rest of this child times the arrays of the other children, which become scalars at $w$.
At a splitting gate the rest is the whole array of the gate, and this array is a product of arrays on pieces of $B$ and on sets outside $B$.
At a leaf the rest is zero, because the maximality of $B$ forces the leaf to be a leaf on $B$.

\begin{proof}
(i) The scopes of the children of $g$ partition $\operatorname{scope}(g)$, and $B\subseteq\operatorname{scope}(g)$.
So the sets $\operatorname{scope}(v)\cap B$ partition $B$.
None of them equals $B$, because no child contains $B$.

(ii) For two gates $u$ and $g$ that contain $B$, let $c_{u,g}(w)$ be the sum, over all chains of wires that lead from $g$ up to $u$, of the product of the multipliers of the wires of the chain.
The empty chain is counted for $g=u$, with the product $1$.
All gates on such a chain contain $\operatorname{scope}(g)$, hence $B$.
Splitting the chains from $g$ up to the root at their first wire $g\to u$ shows that the numbers $c_{\mathrm{root},g}(w)$ satisfy the recursion that defines the contexts, so $c_g(w)=c_{\mathrm{root},g}(w)$.
We prove, by induction from the leaves to the root, that every gate $u$ that contains $B$ satisfies
\begin{equation}\label{eq:PG:fragment-u}
H_{B,u}|_w=\sum_{g}\ c_{u,g}(w)\prod_{v\to g}T_v|_w ,
\end{equation}
with $g$ running over the splitting gates.
For the root this is \eqref{eq:PG:fragment}.

Let $u$ be a leaf that contains $B$.
Its scope is a leaf scope that contains $B$, so it equals $B$ by maximality, and $u$ is one of the $f_j$.
Its only parse product has a factor with scope $B$, so $H_{B,u}=0$.
No chain leads up to $u$ from another gate, and $u$ is not a splitting gate, so the right side of \eqref{eq:PG:fragment-u} is zero as well.

Let $u$ be a sum gate that contains $B$.
Then $\Pi_\varnothing(u)$ is the disjoint union of the $\Pi_\varnothing(v)$ over the wires $v\to u$, so $H_{B,u}=\sum_{v\to u}H_{B,v}$.
A chain from a gate $g\ne u$ up to $u$ ends with a wire $v\to u$, whose multiplier is $1$, so $c_{u,g}(w)=\sum_{v\to u}c_{v,g}(w)$.
A sum gate is not a splitting gate.
So \eqref{eq:PG:fragment-u} for $u$ is the sum of the equations for its children.

Let $u$ be a product gate with a child $v_0$ that contains $B$.
As in the proof of \cref{app:PG:filter}, a parse product of $u$ has a factor with scope $B$ if and only if the member chosen for $v_0$ has one.
So $\Pi_\varnothing(u)$ consists of the choices in which the member for $v_0$ lies in $\Pi_\varnothing(v_0)$, and $H_{B,u}$ is the product of $H_{B,v_0}$ and of the arrays $T_{v'}$ of the other children.
The other children have scopes disjoint from $B$.
Restricting at $w$ gives $H_{B,u}|_w=\mu\,H_{B,v_0}|_w$, where $\mu$ is the multiplier of the wire $v_0\to u$ at $w$.
A chain from $g\ne u$ up to $u$ ends with the wire $v_0\to u$, since $v_0$ is the only child that contains $B$; so $c_{u,g}(w)=\mu\,c_{v_0,g}(w)$.
The gate $u$ is not a splitting gate, and \eqref{eq:PG:fragment-u} for $u$ is $\mu$ times the equation for $v_0$.

Let $u$ be a splitting gate.
No child of $u$ contains $B$, so no parse product of $u$ has a factor with scope $B$, and $H_{B,u}=T_u$ is the product of the arrays $T_v$ of its children.
Hence $H_{B,u}|_w=\prod_{v\to u}T_v|_w$.
No chain leads up to $u$ from another gate that contains $B$, so $c_{u,g}(w)=0$ for $g\ne u$ and $c_{u,u}(w)=1$.
This is \eqref{eq:PG:fragment-u} for $u$.

(iii) By (i) the leaves below the product gate for $g$ have disjoint scopes that partition $B$, apart from the scalar leaf, so $\Phi_w$ is a shared coefficient DAG on $B$, and its array is the right side of \eqref{eq:PG:fragment}.
It has the root, and for each splitting gate $g$ one product gate, one wire to the root, one scalar leaf with its wire, and at most one leaf and one wire for each wire into $g$.
This is at most $1+4S$ gates and wires.
Its parse products are the products below the root.

(iv) One evaluation of $\Gamma$ at $w$ gives the scalars $T_v(w)$ of all gates $v$ whose scope is disjoint from $B$, in $O(S)$ operations, and the contexts are then computed in one pass.
Let $v\to g$ be a wire into a splitting gate with $\operatorname{scope}(v)\cap B\ne\emptyset$.
The table $T_v|_w$ has at most $m^{\abs{B}}$ entries, and each entry is one evaluation of the DAG below $v$, in $O(S)$ operations.
There are at most $S$ such wires.
\end{proof}

A child $v$ of a splitting gate may be the root of a large shared part of $\Gamma$.
It is tabulated as one table on the piece $\operatorname{scope}(v)\cap B$, and the part below it is not multiplied out.
A splitting gate that is reached along many paths gives one product in \eqref{eq:PG:fragment}, and not one product for each path.
This is the reason for the bound $4S+1$.

\subsubsection{The step for one scope and the batched substitution}
\label{sec:app:PG:substitution}

We now carry out the step of \cref{sec:app:PG:step} on the DAG.
The leaves on $B$ keep their place in the DAG and receive new tables.
The expressions of the new tables are stored as separate DAGs and are put into $\Gamma$ later, for all scopes of a stage together.

\begin{lemma}\label{app:PG:onescope}
Let $B\subseteq U$ be a nonempty leaf scope of $\Gamma$ that is maximal under inclusion among the nonempty leaf scopes of $\Gamma$, with the leaves $f_1,\dots,f_r$.
Suppose that a zero test with witness is available for the DAGs $\Gamma_\lambda$ of \cref{app:PG:filter}.
The step for $B$ is the following procedure.
\begin{enumerate}[label=(\alph*)]
\item Find pivots $w_1,\dots,w_t$ by \cref{app:PG:pivots}.
The procedure called for $\lambda$ is the zero test for $\Gamma_\lambda$, and it reports zero if $\Gamma_\lambda$ does not exist.
\item Compute the columns $v_k=X_B|_{w_k}$ for $1\le k\le q$, the coordinates $x_l$ and the coefficients $a_{jk}$ of \cref{app:PG:step}.
\item For $1\le k\le q$ build the DAG $\Phi_{w_k}$ of \cref{app:PG:contexts}, and check that $v_k[x]$ is minus the value of $\Phi_{w_k}$ at $x$, for every coordinate $x$ of $B$.
If a check fails at $x$, return $(x,w_k)$.
\item Otherwise replace the table of every leaf $f_j$ by $Pf_j=\sum_ka_{jk}v_k$, and store for $f_j$ the following DAG $\Psi_j$ on $B$.
Its root is a sum gate.
For every $k$ with $a_{jk}\ne0$ the root has one child, a product gate with two children: a scalar leaf with the value $-a_{jk}$, and the root of $\Phi_{w_k}$.
The DAGs $\Phi_{w_1},\dots,\Phi_{w_q}$ are built once and are used by all the $\Psi_j$.
\end{enumerate}
Then the following hold.
\begin{enumerate}[label=(\roman*)]
\item A coordinate that is returned in (c) is a nonzero coefficient of the array of $\Gamma$.
\item If no check fails, the step does not change the array of $\Gamma$.
It changes the tables of the leaves $f_1,\dots,f_r$ and nothing else; the gates, the wires and the scopes of $\Gamma$ stay as they are.
\item If no check fails, the array of $\Psi_j$ is the new table $Pf_j$ of $f_j$.
\item The parse products of $\Psi_j$ correspond to the pairs of an index $k$ with $a_{jk}\ne0$ and a splitting gate $g$ of $B$.
The factors of such a parse product are two scalar leaves and the leaves on the nonempty sets $\operatorname{scope}(v)\cap B$ for the wires $v\to g$.
There are at most $S^2$ of them.
\item The step makes at most $r$ calls of the zero test and uses at most $\poly(S,d)\,m^{\abs{B}}$ further operations.
\end{enumerate}
\end{lemma}

\begin{proof}
By \eqref{eq:PG:gate-split} the array of $\Gamma$ is $X_B+H_B$, with the explicit tables $f_j$ on $B$ and the arrays $G_j$ on $O=U\setminus B$.
The zero test for $\Gamma_\lambda$ is a zero test with witness for $\sum_j\lambda_jG_j$ by \cref{app:PG:filter}(i), and the vector $g(w)$ is computed as described after that lemma.
So \cref{app:PG:pivots} gives pivots as required in \cref{app:PG:step}, with at most $r$ calls.
By \cref{app:PG:contexts}, the value of $\Phi_{w_k}$ at $x$ is $H_B|_{w_k}[x]$.
Part (i) is therefore \cref{app:PG:step}(ii).

Suppose that no check fails.
Each parse product of $\Gamma$ has at most one factor with scope $B$, so the complements $G_j$ and the rest $H_B$ do not depend on the tables of the leaves on $B$.
After the replacement the array of $\Gamma$ is $\sum_j(Pf_j)\otimes G_j+H_B$, which is $X_B+H_B$ by \eqref{eq:PG:replacement}.
This is (ii).
The array of $\Psi_j$ is $-\sum_ka_{jk}H_B|_{w_k}$, and this is $Pf_j$ by the second equation of \eqref{eq:PG:replacement}, which is (iii).
Part (iv) follows from the form of $\Psi_j$ and from \cref{app:PG:contexts}(iii): a parse product of $\Psi_j$ is a choice of a child of its root, that is, of an index $k$, together with a parse product of $\Phi_{w_k}$, that is, a splitting gate.
There are at most $q\le r\le S$ indices and at most $S$ splitting gates.

For (v), the $r$ DAGs $\Gamma_\lambda$ for the unit vectors $\lambda$ are formed once, in $\poly(S,d)$ operations, and then each of the at most $r$ evaluations of the vector $g$ costs $O(rS)$ operations; the choice of the vectors $\lambda$ costs $\poly(r)$.
\Cref{app:PG:step}(iv) costs $O(r^3m^{\abs{B}})$, the $q\le r$ DAGs $\Phi_{w_k}$ cost $O(rS^2m^{\abs{B}})$ by \cref{app:PG:contexts}(iv), and each check evaluates a DAG of size $O(S)$ at $m^{\abs{B}}$ coordinates.
With $r\le S$ the total is $\poly(S,d)\,m^{\abs{B}}$.
\end{proof}

A stage processes several scopes, one after the other, and substitutes afterwards.

\begin{lemma}\label{app:PG:substitution}
Let $\mathcal B$ be a set of nonempty leaf scopes of $\Gamma$, each of which is maximal under inclusion among the nonempty leaf scopes of $\Gamma$.
Suppose that the step of \cref{app:PG:onescope} has been carried out for every $B\in\mathcal B$, one scope after the other in any order, and that no check has failed.
Let $\Gamma'$ be obtained from $\Gamma$ as follows: every leaf $f$ whose scope lies in $\mathcal B$ is removed, and the root of its stored DAG $\Psi_f$ is joined to every gate to which $f$ was joined, by as many wires.
\begin{enumerate}[label=(\roman*)]
\item $\Gamma'$ is a shared coefficient DAG on $U$, and its array is the array that $\Gamma$ had before the steps.
\item $\Gamma'$ has at most $12S^2$ gates and wires.
\item Every gate of $\Gamma'$ that is not a leaf is a gate of $\Gamma$ that is not a leaf, with the same scope, or it is a new gate whose scope is a member of $\mathcal B$.
Every leaf of $\Gamma'$ is a leaf of $\Gamma$ whose scope is not in $\mathcal B$, or a scalar leaf, or a new leaf whose scope is a nonempty set $\operatorname{scope}(v)\cap B$, where $B\in\mathcal B$ and $v$ is a child of a gate of $\Gamma$ that splits $B$.
\item Every parse product of $\Gamma'$ arises from one parse product $P$ of $\Gamma$ by replacing every factor $f$ of $P$ whose scope lies in $\mathcal B$ by the factors of one parse product of $\Psi_f$.
Consequently
\[
\nu(\Gamma')\le\nu(\Gamma)\,S^{2n},
\]
if no parse product of $\Gamma$ has more than $n$ factors with a scope in $\mathcal B$.
\end{enumerate}
\end{lemma}

\begin{proof}
The steps do not change the gates, the wires and the scopes of $\Gamma$.
So when the step for a scope of $\mathcal B$ is carried out after the steps for other scopes, this scope is still a leaf scope that is maximal, and \cref{app:PG:onescope} applies to $\Gamma$ with its current tables.
By part (ii) of that lemma the array of $\Gamma$ is the same after all steps as before.

Let $f$ be a leaf with scope $B\in\mathcal B$.
The DAG $\Psi_f$ consists of scalars and of explicit tables that were computed during the step for $B$, and by \cref{app:PG:onescope}(iii) its array is the table that $f$ received in this step.
The later steps change only tables of leaves with other scopes.
So at the end the array of $\Psi_f$ is still the table of $f$.
The root of $\Psi_f$ is a sum gate with the scope $B$.
Replacing a leaf by a gate with the same scope and the same array leaves the array of every gate unchanged.
This proves (i).

(ii) For $B\in\mathcal B$ let $r_B$ be the number of leaves with scope $B$ and $q_B\le r_B$ the number of its checked columns.
The $q_B$ DAGs $\Phi_{w_k}$ have at most $4S+1$ gates and wires each, by \cref{app:PG:contexts}(iii).
The DAG $\Psi_f$ of one leaf adds its root and, for each $k$, at most one product gate, one scalar leaf and three wires, that is, at most $1+5q_B$ gates and wires.
The leaves with scopes in $\mathcal B$ are distinct gates of $\Gamma$, so $\sum_Br_B\le S$, and $q_B\le r_B\le S$.
Hence the number of gates and wires of $\Gamma'$ is at most
\[
S+\sum_{B\in\mathcal B}q_B(4S+1)+\sum_{B\in\mathcal B}r_B(1+5q_B)\ \le\ S+S(4S+1)+S+5S^2\ \le\ 12S^2 .
\]

(iii) The new gates are the gates of the DAGs $\Psi_f$ and $\Phi_{w_k}$.
Those that are not leaves are sum gates and product gates with the scope $B$.
Their leaves are scalar leaves and the leaves of \cref{app:PG:contexts}(iii).

(iv) By the definition of the parse products, a parse product of $\Gamma'$ is a parse product of $\Gamma$ together with a choice of a parse product of $\Psi_f$ for each of its factors $f$ with a scope in $\mathcal B$.
By \cref{app:PG:onescope}(iv) there are at most $S^2$ choices for each such factor.
\end{proof}

Part (ii) is the bound $S_{i+1}=O(S_i^2)$ for the number of gates and wires after a stage.
It counts gates and wires, and it does not count a copy of a checked column for each leaf that uses the column.
Part (iii) says where the scopes of the next stage come from: a new leaf is a piece of a processed scope, and a new gate that is not a leaf carries a processed scope.
If a replaced table is zero, its DAG $\Psi_f$ is a sum gate without children, and the parse products through $f$ disappear.

\subsubsection{The recursion in stages}
\label{sec:app:PG:staged}

The algorithm is a recursion with two parameters, the surviving domain and the stage.
A query of a step removes a scope from the domain and stays in the same stage.
When all scopes of a stage have been processed, the stored replacements are substituted, and the algorithm moves to the next stage on the same domain.
Which scopes are processed at which stage is prescribed in advance.
The prescription differs between the applications, and so does the argument that the scopes of a stage are maximal when their turn comes.
We therefore state the recursion and its cost for an arbitrary prescription, with the maximality as a hypothesis.

\begin{definition}\label{app:PG:staged-def}
Fix the input, a sum of $N$ explicit partition products on $d$ groups, and let $\Gamma_0$ be the shared coefficient DAG that consists of a root sum gate over $N$ product gates of leaves, one product gate for each product of the input.
Fix an integer $H\ge0$ and pairwise disjoint families $\mathcal D_1,\dots,\mathcal D_H$ of nonempty sets of groups.
The members of $\mathcal D_i$ are the scopes to be processed at stage $i$.
Fix a number $0<\tau<1$ and a zero test with witness for explicit lists of partition products, the terminal test.
The recursion in stages is the following procedure.
An invocation receives a set $U$ of $D$ groups, its surviving domain, a shared coefficient DAG $\Gamma$ on $U$, and a stage $i$ with $1\le i\le H+1$.
The first invocation receives all $d$ groups, the DAG $\Gamma_0$ and the stage $1$.
\begin{enumerate}[label=(\alph*)]
\item If $D\le(1-\tau)d$, the invocation evaluates $\Gamma$ at all coordinates of $U$ and returns a coordinate with a nonzero value if there is one.
This is the dense cutoff, and we say that the invocation is above the cutoff if $D>(1-\tau)d$.
\item If the invocation is above the cutoff and $i=H+1$, it writes out the parse products of $\Gamma$ as an explicit list of partition products on $U$, applies the terminal test to this list and returns its answer.
\item If the invocation is above the cutoff and $i\le H$, let $\mathcal B$ be the set of the leaf scopes of $\Gamma$ that belong to $\mathcal D_i$.
The invocation carries out the step of \cref{app:PG:onescope} for every $B\in\mathcal B$, one scope after the other.
The zero test for $\Gamma_\lambda$ in the step for $B$ is a new invocation, with the domain $U\setminus B$, the DAG $\Gamma_\lambda$ and the same stage $i$.
We call it a query.
If a check fails, the invocation returns the coordinate of \cref{app:PG:onescope}(c).
Otherwise it forms the DAG $\Gamma'$ of \cref{app:PG:substitution} and continues as the invocation with the domain $U$, the DAG $\Gamma'$ and the stage $i+1$.
We call this a transition.
\end{enumerate}
\end{definition}

In (b) a parse product is written as the product of its scalar factors and the list of its leaves with nonempty scope.
By \cref{app:PG:lem-parse} it is a partition product on $U$, and the sum of the list is the array of $\Gamma$.
A query works on its own copy of the tables that it changes.

The scopes that occur in the course of the recursion are described by the next lemma.
It is the source of the information on scopes that the applications need.

\begin{lemma}\label{app:PG:scopes}
Consider an invocation of the recursion in stages, with the domain $U$ and the DAG $\Gamma$.
It descends from the first invocation by a chain of queries and transitions.
Let $\mathcal Q$ be the set of all scopes that were processed before the transitions of this chain, that is, the union of the sets $\mathcal B$ of these transitions.
\begin{enumerate}[label=(\roman*)]
\item Every leaf of $\Gamma$ has the empty scope, or it is a leaf of the input whose scope lies in $U$, or it was created at one of these transitions and its scope is a set $\operatorname{scope}(v)\cap B$ as in \cref{app:PG:substitution}(iii).
Every nonempty leaf scope of $\Gamma$ is contained in an original scope, so the tables of $\Gamma$ have at most $m^h$ entries.
\item Every gate of $\Gamma$ that is not a leaf has the scope $U$ or the scope $Q\cap U$ for a member $Q$ of $\mathcal Q$.
\item Let $B$ be a nonempty leaf scope of $\Gamma$ and let $v$ be a child of a gate of $\Gamma$ that splits $B$.
Then $\operatorname{scope}(v)\cap B=Q'\cap B$, where $Q'$ is the scope of a leaf of $\Gamma$ or a member of $\mathcal Q$.
\item Let $\mathcal I$ be a family of sets of groups that contains all original scopes and that contains the intersection of any two of its members when this intersection is not empty.
Then all nonempty leaf scopes of $\Gamma$ and all members of $\mathcal Q$ belong to $\mathcal I$.
\end{enumerate}
\end{lemma}

\begin{proof}
We argue by induction along the chain.
For the first invocation $\mathcal Q$ is empty, the leaves of $\Gamma_0$ are the factors of the input, and the gates that are not leaves are the root and the product gates, whose scope is the set of all groups.

Consider a query that an invocation with the domain $U$ and the DAG $\Gamma$ makes for a scope $B$.
Its domain is $U\setminus B$, its DAG is $\Gamma_\lambda$, and its set $\mathcal Q$ is the same.
By \cref{app:PG:filter}(ii) the leaves of $\Gamma_\lambda$ are scalar leaves and leaves of $\Gamma$ with a scope disjoint from $B$, which gives (i).
A gate of $\Gamma_\lambda$ that is not a leaf is a gate of $\Gamma$ with a scope disjoint from $B$, or a gate $g^\lambda$ with the scope $\operatorname{scope}(g)\setminus B$.
In the first case the scope is not $U$, since $B$ is a nonempty subset of $U$; so it is $Q\cap U$, and this set equals $Q\cap(U\setminus B)$.
In the second case the scope is $U\setminus B$ or $(Q\cap U)\setminus B=Q\cap(U\setminus B)$.
This gives (ii).

Consider a transition, from $\Gamma$ to $\Gamma'$ on the same domain $U$.
The set $\mathcal Q$ grows by the set $\mathcal B$ of the scopes processed.
By \cref{app:PG:substitution}(iii) a gate of $\Gamma'$ that is not a leaf is such a gate of $\Gamma$, or it is new and its scope is a member $B$ of $\mathcal B$, and $B=B\cap U$.
The leaves of $\Gamma'$ are leaves of $\Gamma$, scalar leaves, and new leaves with a scope $\operatorname{scope}(v)\cap B$.
A new leaf scope lies in $B$, and $B$ is a leaf scope of $\Gamma$, so by induction it lies in an original scope.
This gives (i) and (ii).

For (iii), if $v$ is a leaf we take $Q'=\operatorname{scope}(v)$.
Otherwise the scope of $v$ is $U$ or $Q\cap U$ by (ii).
It is not $U$, because $v$ does not contain $B$ and $B\subseteq U$.
So $\operatorname{scope}(v)\cap B=Q\cap U\cap B=Q\cap B$.

For (iv) we use induction along the chain once more.
The leaf scopes of $\Gamma_0$ are original scopes.
A query does not create leaf scopes and does not change $\mathcal Q$.
At a transition, the members of $\mathcal B$ are leaf scopes of $\Gamma$, so they lie in $\mathcal I$ by induction.
A new leaf scope is a nonempty set $Q'\cap B$ by (iii), with $B\in\mathcal B$ and with $Q'$ a leaf scope of $\Gamma$ or a member of $\mathcal Q$.
Both sets lie in $\mathcal I$ by induction, and so does their intersection.
\end{proof}

The proposition collects what is true for every prescription of stages.
Its hypothesis is the maximality that \cref{app:PG:contexts} needs.

\begin{proposition}\label{app:PG:staged}
Consider the recursion in stages of \cref{app:PG:staged-def}.
Assume that in every invocation above the cutoff, at a stage $i\le H$ and with a DAG $\Gamma$, every leaf scope of $\Gamma$ that belongs to $\mathcal D_i$ is maximal under inclusion among the nonempty leaf scopes of $\Gamma$.
For $1\le i\le H$ let $\ell_i\ge1$ be a lower bound for the sizes of the members of $\mathcal D_i$, and put
\[
A=N+d+2,\qquad E=1+\sum_{i=1}^{H}2^{i-1}\Bigl(1+\frac d{\ell_i}\Bigr).
\]
There is an absolute constant $c_1$ such that the following hold.
\begin{enumerate}[label=(\roman*)]
\item If the terminal test is correct on the lists that it receives, every invocation is a correct zero test with witness for the array of its DAG.
In particular the first invocation is a correct zero test with witness for the input.
\item The DAG of an invocation at stage $i$ has at most $(12A^2)^{2^{i-1}}$ gates and wires.
\item An invocation at a stage $i\le H$ makes at most $(12A^2)^{2^{i-1}}$ queries and one transition, and each of its queries has a domain with at least $\ell_i$ fewer groups.
The recursion has at most $A^{c_1E}$ invocations.
\item The list that an invocation writes out in step (b) has at most
\[
N\prod_{i=1}^{H}(12A^2)^{2^{i}d/\ell_i}\ \le\ A^{c_1\left(1+\sum_{i}2^{i-1}d/\ell_i\right)}
\]
products.
\item Apart from its queries, its transition and its terminal test, an invocation uses at most $A^{c_1E}\,\bigl(m^h+m^{(1-\tau)d}\bigr)$ operations.
\end{enumerate}
Consequently the recursion costs at most
\[
A^{2c_1E}\,\poly(\log(2m))\,\bigl(m^h+m^{(1-\tau)d}\bigr)
\]
in time, plus the cost of at most $A^{c_1E}$ runs of the terminal test, each on a list of at most $A^{c_1E}$ partition products on more than $(1-\tau)d$ groups.
\end{proposition}

The proof repeats, for an arbitrary prescription, the count of the cost that goes with the dense cutoff.
The size of the DAG is squared at each transition and does not grow at a query.
A stage $i$ is entered once and repeated after each query, and at most $d/\ell_i$ queries of this stage lie on one path of the recursion; this gives the term $2^{i-1}(1+d/\ell_i)$ of $E$.

\begin{proof}
(ii) Let $S_0$ be the number of gates and wires of $\Gamma_0$.
It has one root, $N$ product gates, at most $N(d+1)$ leaves, among them at most one scalar coefficient for each product, and at most $N+N(d+1)$ wires, so $S_0\le1+4N+2Nd\le A^2$.
We show that the DAG of an invocation at stage $i$ has at most $(12A^2)^{2^{i-1}}/12$ gates and wires.
For $i=1$ the DAG is $\Gamma_0$ or arises from it by queries, and a query does not increase the size by \cref{app:PG:filter}(iii).
A transition from stage $i$ to stage $i+1$ replaces a DAG of size $S$ by one of size at most $12S^2$, by \cref{app:PG:substitution}(ii), and
\[
12\Bigl(\frac{(12A^2)^{2^{i-1}}}{12}\Bigr)^{2}=\frac{(12A^2)^{2^{i}}}{12} .
\]
Queries at stage $i+1$ again do not increase the size.

(i) We use induction on the number $D$ of groups of the domain and, for equal $D$, downward induction on the stage.
An invocation that is not above the cutoff evaluates all coefficients.
An invocation at stage $H+1$ above the cutoff applies the terminal test to a list whose sum is the array of its DAG.
Let an invocation above the cutoff be at a stage $i\le H$.
Its queries have smaller domains, so they are correct by induction.
By the hypothesis of the proposition, \cref{app:PG:onescope,app:PG:substitution} apply.
A coordinate returned after a failed check is a nonzero coefficient of the array of $\Gamma$, by \cref{app:PG:onescope}(i).
If no check fails, $\Gamma'$ has the array of $\Gamma$ by \cref{app:PG:substitution}(i), and the invocation with $\Gamma'$ at stage $i+1$ is correct by induction.

(iii) In the step for a scope $B$ the number of queries is at most the number of leaves of $\Gamma$ with scope $B$, by \cref{app:PG:onescope}(v).
So the number of queries of an invocation is at most the number of leaves of $\Gamma$, which is at most the bound of (ii).
A query for $B$ removes the groups of $B$, and $\abs{B}\ge\ell_i$.

We count the invocations.
They form a tree: the children of an invocation are its queries and the invocation that follows its transition.
Put $\beta_i=(12A^2)^{2^{i-1}}$; by the bound shown under (ii), an invocation at stage $i$ has at most $\beta_i/12+1\le\beta_i$ children.
Consider a path from the first invocation downwards.
The queries of stage $i$ on this path remove pairwise disjoint sets of at least $\ell_i$ groups, so there are at most $d/\ell_i$ of them, and the path has at most one transition out of stage $i$.
So at most $n_i=1+\floor{d/\ell_i}$ edges of the path leave an invocation of stage $i$.
By induction on the tree, the number of its leaves is at most $\prod_i\beta_i^{\,n_i}$: an invocation of stage $i$ has at most $\beta_i$ children, and below each child one edge fewer may leave an invocation of stage $i$.
Every path has at most $\sum_in_i\le E$ edges.
Since $12A^2\le A^5$ for $A\ge3$, the number of invocations is at most
\[
(E+1)\prod_{i=1}^{H}\beta_i^{\,n_i}\le(E+1)\,A^{5\sum_i2^{i-1}(1+d/\ell_i)}\le A^{6E} ,
\]
where we used $E+1\le3^E\le A^E$.

(iv) The DAG $\Gamma_0$ has $N$ parse products.
A query does not increase the number of parse products, by \cref{app:PG:filter}(iv).
Consider a transition out of stage $i$, from a DAG $\Gamma$ of size $S$ on a domain $U$.
The factors of one parse product of $\Gamma$ whose scopes lie in $\mathcal B\subseteq\mathcal D_i$ have pairwise disjoint scopes of size at least $\ell_i$ in $U$, so there are at most $d/\ell_i$ of them.
By \cref{app:PG:substitution}(iv), $\nu(\Gamma')\le\nu(\Gamma)\,S^{2d/\ell_i}\le\nu(\Gamma)\,\beta_i^{\,2d/\ell_i}$.
An invocation at stage $H+1$ descends from the first one by queries and by one transition out of each stage, which gives the product in (iv).
It is at most $A\cdot A^{10\sum_i2^{i-1}d/\ell_i}$.

(v) Let the invocation be above the cutoff at a stage $i\le H$, with a DAG of size $S\le\beta_i$.
It processes at most $S$ scopes, each of size at most $h$ by \cref{app:PG:scopes}(i).
By \cref{app:PG:onescope}(v) the steps cost $\poly(S,d)\,m^h$ operations, the DAGs $\Gamma_\lambda$ of its at most $S$ queries are formed in $\poly(S,d)$ operations each, and the substitution costs $O(S^2)$.
An invocation at stage $H+1$ writes out its parse products.
After the gates without parse products have been removed, every partial choice extends to a parse product, and the parse products are enumerated at a cost of $\poly(S,d)$ operations for each of them.
An invocation that is not above the cutoff evaluates a DAG of size $S$ at no more than $m^{(1-\tau)d}$ coordinates.
All these numbers are at most $A^{c_1E}(m^h+m^{(1-\tau)d})$ for a suitable absolute constant $c_1$, because $S\le A^{5\cdot2^{H}}$ and $2^H\le E$, and by (iv).

The final statement is the product of the number of invocations in (iii) and the cost in (v).
An operation is an operation in the field or on an address of $O(d\log(2m))$ bits, which accounts for the factor $\poly(\log(2m))$ after $c_1$ has been enlarged.
\end{proof}

\subsection{The height criterion and two levels of scopes}
\label{sec:app:PG:height}

The recursion in stages needs two things from an application: a prescription of the scopes that are processed at each stage, and the maximality of these scopes when their stage comes.
The first application takes all intersections of original scopes that are larger than $b$, and processes such an intersection at the stage given by the length of the longest chain of large intersections that ends at it.
A large scope that is present at its stage is then maximal, because the larger scopes have earlier stages and have been processed already.
When all stages are done, every leaf is small, and the test for small-scope mass at a constant threshold finishes with the full mass.
The cost depends on the number of stages and on the sizes of the scopes of each stage.
No small-scope mass of the supplied partitions is needed, and the partitions may cross in an arbitrary way.

Fix a prime $p$ and a constant $0<\eta<1$.
The input is a sum $F$ of $N$ explicit partition products over $\F_p$ on $d$ groups of alphabet at most $m\ge2$, and all original scopes have size at most $h\le(1-\eta)d$.
Let $\mathcal I$ be the set of all nonempty intersections of one or more original scopes.
Fix an integer $b\ge1$.
For a member $C$ of $\mathcal I$ with $\abs{C}>b$, the rank $\rho(C)$ is the largest length $n$ of a chain $C_1\supsetneq C_2\supsetneq\dots\supsetneq C_n=C$ of members of $\mathcal I$ that are all larger than $b$.
Let $H$ be the largest rank, with $H=0$ if no member is larger than $b$.
In a chain of maximal length that ends at a member of rank $H$, the $j$-th member has rank $j$; otherwise the chain could be lengthened.
So every rank from $1$ to $H$ occurs, and for $1\le i\le H$ we let $\ell_i$ be the smallest size of a member of rank $i$.
A strict subset of a member of rank $i$ that is a member larger than $b$ has rank at least $i+1$, because the chain can be continued.
We call $H$ the height of the input.

\begin{theorem}\label{app:PG:height}
In the situation just described put
\[
E=1+\sum_{i=1}^{H}2^{i-1}\Bigl(1+\frac{d}{\ell_i}\Bigr).
\]
There is a deterministic zero test with witness, returning a coefficient of the original input, in time
\begin{equation}\label{eq:PG:height-time}
(N+d+2)^{O_{p,\eta,b}(E)}\,\poly(\log(2m))\,m^{(1-\epsilon)d},
\end{equation}
with a fixed $\epsilon>0$ that depends only on $p$, $\eta$ and $b$.
Moreover the following hold.
\begin{enumerate}[label=(\roman*)]
\item If $E=o(d)$, the term exponent is $o(d)$, with a factor polynomial in the degree, uniformly in $m$, by the fallback of \cref{src:10.1:cor1}.
\item If every member of $\mathcal I$ has at most $b$ or at least $\ell>b$ groups, then $E\le2^H(1+d/\ell)$.
\end{enumerate}
\end{theorem}

No small-scope mass of the original patterns, no laminar structure and no bound on the number of patterns is assumed.
The hypothesis concerns the intersection closure: its chains of large members must be short, or the members deep in the chains must still be large.
Part (ii) is the case of a uniform gap between small and large members, where the exponent is $O(2^H(1+d/\ell))$.

The proof runs the recursion in stages of \cref{app:PG:staged-def}, with the members of rank $i$ as the scopes of stage $i$.
Two facts have to be checked.
A large leaf that is present at stage $i$ has rank at least $i$, and a scope of rank $i$ that is present at stage $i$ is maximal.
Both follow from the description of the pieces in \cref{app:PG:scopes,app:PG:contexts}.

\begin{proof}
Put $A=N+d+2$.

\smallskip\noindent
Step 1: the large members and their ranks.
Every member $C$ of $\mathcal I$ larger than $b$ is the intersection of at most $\rho(C)\le H$ original scopes.
Indeed, write $C=S_1\cap\dots\cap S_t$ with original scopes $S_j$, and put $T_j=S_1\cap\dots\cap S_j$.
The sets $T_j$ contain $C$, so they are members larger than $b$, and $T_1\supseteq T_2\supseteq\dots\supseteq T_t=C$.
The distinct sets among them form a strictly decreasing chain of members larger than $b$ that ends at $C$, so there are at most $\rho(C)$ of them.
The scope $S_1$ together with the scopes $S_j$ for which $T_j\ne T_{j-1}$ has the intersection $C$, and there are at most $\rho(C)$ of these scopes.

For $n\ge1$ let $\mathcal L_n$ be the set of the members larger than $b$ that are intersections of at most $n$ original scopes.
The algorithm computes $\mathcal L_1,\mathcal L_2,\dots$, where $\mathcal L_{n+1}$ is obtained by intersecting the members of $\mathcal L_n$ with the original scopes and keeping the intersections larger than $b$, and it stops at the first $n$ with $\mathcal L_{n+1}=\mathcal L_n$.
Then $\mathcal L_n$ contains every member $C$ larger than $b$.
To see this, write $C=S_1\cap\dots\cap S_t$ as above: $T_1\in\mathcal L_1\subseteq\mathcal L_n$, and if $T_j\in\mathcal L_n$, then $T_{j+1}=T_j\cap S_{j+1}$ is larger than $b$ and lies in $\mathcal L_{n+1}=\mathcal L_n$.
By the first paragraph $\mathcal L_H$ already contains all members larger than $b$, so the algorithm stops with $n\le H$.
There are at most $Nd$ original scopes, so $\abs{\mathcal L_n}\le(Nd+1)^{H}$, and each pass of the computation costs $(Nd+2)^{O(H)}$ operations.
The ranks are then computed by a dynamic program over the members ordered by decreasing size, with $\rho(C)=1+\max\{\rho(C'):C'\supsetneq C\}$ and the maximum of the empty set equal to $0$.
This preprocessing costs $(Nd+2)^{O(H)}$ operations, which is at most $A^{O(E)}$ because $H\le2^H\le E$.
If $H=0$, all original scopes have at most $b$ groups, and the algorithm applies the terminal test of Step 2 to the input itself.

\smallskip\noindent
Step 2: the recursion.
We run the recursion in stages of \cref{app:PG:staged-def} with the families
\[
\mathcal D_i=\{C\in\mathcal I:\ \abs{C}>b,\ \rho(C)=i\}\qquad(1\le i\le H),
\]
which are pairwise disjoint and whose members have at least $\ell_i$ groups, with $\tau=\eta/4$, and with the test of \cref{app:PG:terminal-all} for $\theta=1$ and the constant $\eta/2$ in place of $\eta$ as the terminal test.
By \cref{app:PG:scopes}(iv), applied to $\mathcal I$, every nonempty leaf scope of every invocation is a member of $\mathcal I$, so its rank is defined when it is larger than $b$, and the algorithm reads it from the table of Step 1.

\smallskip\noindent
Step 3: large leaves at stage $i$ have rank at least $i$.
We show by induction along the chain of an invocation at stage $i$ that every leaf scope of its DAG that is larger than $b$ has rank at least $i$.
At stage $1$ there is nothing to show, and a query creates no leaf scope.
Consider a transition from stage $i$ to stage $i+1$.
All leaves whose scopes lie in $\mathcal D_i$ are replaced.
A leaf of the old DAG that stays and is larger than $b$ has rank at least $i$ by induction and rank different from $i$, so its rank is at least $i+1$.
A new leaf has as scope a proper subset of a processed scope $B$ of rank $i$, by \cref{app:PG:substitution}(iii) and \cref{app:PG:contexts}(i).
If it is larger than $b$, its rank is at least $i+1$, as remarked before the theorem.

\smallskip\noindent
Step 4: maximality.
Let $B\in\mathcal D_i$ be a leaf scope of the DAG of an invocation at stage $i$, and suppose that a leaf scope $C$ of this DAG satisfies $C\supsetneq B$.
Then $C$ is a member of $\mathcal I$ larger than $b$, so $\rho(C)\ge i$ by Step 3.
A chain of length $\rho(C)$ that ends at $C$ can be continued by $B$, so $\rho(B)\ge i+1$, which contradicts $\rho(B)=i$.
So the hypothesis of \cref{app:PG:staged} holds, and so do its conclusions.

\smallskip\noindent
Step 5: the terminal lists.
By Step 3 an invocation at stage $H+1$ has no leaf scope larger than $b$, since such a scope would have rank at least $H+1$.
So the list that it writes out consists of partition products all of whose blocks have at most $b$ groups, and the blocks of size at most $b$ cover all $D$ groups of its domain.
The blocks lie in original scopes by \cref{app:PG:scopes}(i), so they have at most $h$ groups.
Above the cutoff $D>(1-\eta/4)d$, and therefore
\[
h\le(1-\eta)d\le\Bigl(1-\frac\eta2\Bigr)\Bigl(1-\frac\eta4\Bigr)d\le\Bigl(1-\frac\eta2\Bigr)D .
\]
So \cref{app:PG:terminal-all} applies with $\theta=1$ and with $\eta/2$ in place of $\eta$.
For a list of $M$ products it costs $(M+2)^{O_{p,b,\eta}(1)}\,\poly(D,\log(2m))\,m^{(1-\epsilon_1)D}$, with $\epsilon_1>0$ depending only on $p$, $b$ and $\eta$.

\smallskip\noindent
Step 6: correctness and cost.
By \cref{app:PG:staged}(i) and Step 5, the first invocation is a correct zero test with witness for $F$, and a witness is a coefficient of the input.
By \cref{app:PG:staged}, the recursion costs at most $A^{2c_1E}\,\poly(\log(2m))\,(m^h+m^{(1-\eta/4)d})$, plus at most $A^{c_1E}$ terminal tests on lists of at most $A^{c_1E}$ products.
By Step 5 each terminal test costs at most $A^{O(E)}\,\poly(\log(2m))\,m^{(1-\epsilon_1)d}$, since $D\le d$ and $\poly(D)\le A^{O(1)}$.
With the preprocessing of Step 1 this is \eqref{eq:PG:height-time} for $\epsilon=\min(\eta/4,\epsilon_1)$.

\smallskip\noindent
Step 7: the two consequences.
For (i), let $\gamma$ be the constant of \cref{src:10.1:cor1}.
If $N\le d^{\gamma}$ we use \cref{src:10.1:cor1}(i).
Otherwise $A\le(N+2)^{1+1/\gamma}$, and \eqref{eq:PG:height-time} is $(N+2)^{O(E)}\,\poly(\log(2m))\,m^{(1-\epsilon)d}$ with $E=o(d)$.
For (ii), $\ell_i\ge\ell$ for every $i$, so
\[
E\le1+(2^H-1)\Bigl(1+\frac d\ell\Bigr)\le2^H\Bigl(1+\frac d\ell\Bigr).\qedhere
\]
\end{proof}

The height may grow with $d$, as the next example shows.

\begin{example}\label{app:PG:ex-walsh}
Let $k$ be large, put $q=2^{\ceil{3k/2}}$ and $d=2^kq$, and divide the groups into $2^k$ cells of $q$ groups each, indexed by the vectors $x\in\F_2^k$.
For every nonzero $v\in\F_2^k$ take the partition of the groups into the two unions of cells $\{x:v\cdot x=0\}$ and $\{x:v\cdot x=1\}$; these are the bipartitions of \cref{src:10.4:prop2}, with every group replaced by a cell.
Take also the partition of the groups into single groups, so that the blocks of the list are not all unions of cells.
The blocks have $d/2$ groups or one group, so the list is admissible with $\eta=1/2$, and we fix any $b\ge1$.

An intersection of blocks of the bipartitions is the union of the cells of a nonempty affine subspace of $\F_2^k$, and every affine subspace of codimension $i\ge1$ arises.
An intersection with a block of the last partition is a single group.
So the members of $\mathcal I$ larger than $b$ are the unions of the cells of the affine subspaces of codimension $i$ with $1\le i\le k$, and such a member has $2^{k-i}q$ groups.
A strictly decreasing chain of affine subspaces of codimension at least one that ends at a subspace of codimension $i$ has at most $i$ members, and such chains of length $i$ exist.
So the rank is the codimension, $H=k$, $\ell_i=2^{k-i}q$ and $d/\ell_i=2^i$.
Hence
\[
E=1+\sum_{i=1}^{k}2^{i-1}\bigl(1+2^{i}\bigr)\le2\cdot4^k\le2\,d^{4/5}=o(d),
\]
because $d\ge2^{5k/2}$.
\Cref{app:PG:height} therefore gives a sublinear term exponent, although the height $k$ grows.

The list has no common fixed positive fractional margin in the sense of \cref{src:10.4:def1}.
Let $w\in[-1/2,1/2]^d$ have sum zero, and let $W_x$ be the sum of $w$ over the cell $x$, so that $\abs{W_x}\le q/2$ and $\sum_xW_x=0$.
The margin of the bipartition for $v$ is $\abs{\sum_xW_x(-1)^{v\cdot x}}$, and by the orthogonality of the characters, as in \cref{src:10.4:prop2}(i),
\[
\sum_{v\ne0}\Bigl(\sum_xW_x(-1)^{v\cdot x}\Bigr)^2=2^k\sum_xW_x^2\le2^k\cdot2^k\frac{q^2}{4}=\frac{d^2}{4} .
\]
So some bipartition of the list has margin at most $d/(2\sqrt{2^k-1})=o(d)$.
The example shows a growing height with a sublinear exponent.
It is not a claim that every other algorithm fails on this family.
Without the cells, that is for $q=1$, the members of rank $i$ have $2^{k-i}$ groups, only the ranks with $2^{k-i}>b$ occur, and $E$ is of the order of $d^2/b^2$; the theorem says nothing about the Walsh bipartitions themselves, nor about unrestricted lists of scopes.
\end{example}

\begin{remark}\label{app:PG:rem-selected}
The proof of \cref{src:10.7:thm2} runs the recursion in stages of \cref{app:PG:staged-def} with the families $\mathcal D_i=\{B\in\mathcal D:j(B)=i\}$ and with the cutoff $\tau=\min(\eta,\delta)/4$.
The closure of \cref{src:10.7:def2} contains all original scopes and the nonempty intersections of any two of its members, so \cref{app:PG:scopes}(iv) applies to it, and every nonempty leaf scope of every invocation is a member of it.
With this, Step 1 of the proof of \cref{src:10.7:lem4} is the maximality required by \cref{app:PG:staged}.
Step 2 of that proof uses \cref{app:PG:scopes}(ii) and (iii) for the scopes of the gates and the pieces, \cref{app:PG:contexts}(i) to (iii) for the pieces of a checked column and the summed contexts, \cref{app:PG:onescope}(iv) for the parse products of a stored replacement, and \cref{app:PG:substitution}(iv) for the effect of the substitution on the parse products.
Step 3 of that proof is \cref{app:PG:filter}(iv).
The count in Step 1 of the proof of \cref{src:10.7:thm2} is \cref{app:PG:staged}(ii) to (v), and its bound $S_{i+1}=O(S_i^2)$ is \cref{app:PG:substitution}(ii).
For the selected collection of all members of the closure larger than $b$, the stage $j(B)$ of \cref{src:10.7:def4} is the rank $\rho(B)$, all weights are cardinalities, and \cref{src:10.7:thm2} gives the bound \eqref{eq:PG:height-time}.
The two statements differ in the preprocessing: \cref{src:10.7:thm2} constructs the whole closure with the singletons at the cost $2^{O(d)}\poly(N,d)$, and Step 1 above constructs only the members larger than $b$, at the cost $(Nd+2)^{O(H)}$.
\end{remark}

\subsubsection{Two levels with an additive exponent}
\label{sec:app:PG:twolevel-dag}

In \cref{app:PG:twolevel-product} the list is expanded after the outer scopes have been fragmented, and the inner recursion starts from the expanded list.
The two exponents then multiply.
On a shared coefficient DAG the replacements of the outer scopes are substituted into the DAG, and the size of the DAG stays polynomial in $N$ and $d$ after both levels.
Each level then adds its own term to the exponent.

\begin{theorem}\label{app:PG:twolevel}
Under the hypotheses of \cref{app:PG:def-twolevel} there is a deterministic zero test with witness, returning a coefficient of the original input, in time
\begin{equation}\label{eq:PG:twolevel-time}
(N+d+2)^{O_{p,b,\eta,\delta}(1+d/\ell_1+d/\ell_2)}\,\poly(\log(2m))\,m^{(1-\epsilon)d},
\end{equation}
with a fixed $\epsilon>0$ that depends only on $p$, $b$, $\eta$ and $\delta$.
In particular, if $\ell_1\to\infty$ and $\ell_2\to\infty$, the term exponent is $o(d)$, with a factor polynomial in the degree, by the fallback of \cref{src:10.1:cor1}.
No condition on the product of $d/\ell_1$ and $d/\ell_2$ is needed.
\end{theorem}

The proof has three parts.
Firstly, the outer scopes are maximal at the first stage, and their pieces are inner or small.
Secondly, the inner scopes are maximal at the second stage, and their pieces are small; for this we show that an inner scope that can occur at the second stage either lies in an outer scope or meets it in at most $b$ groups.
Thirdly, a weight invariant of the kind used in \cref{src:10.7:lem4} shows that the small blocks at the end carry the mass that condition (3) promises.

\begin{proof}
Put $\tau=\min(\delta,\eta)/4$ and $A=N+d+2$.
We run the recursion in stages of \cref{app:PG:staged-def} with $H=2$, $\mathcal D_1=\mathcal L_1$ and $\mathcal D_2=\mathcal L_2$, which are disjoint, with the cutoff $\tau$, and with the test of \cref{app:PG:terminal-all} for $\theta=\delta/2$ and the constant $\eta/2$ in place of $\eta$ as the terminal test.
The numbers $\ell_1$ and $\ell_2$ are lower bounds for the sizes of the members of $\mathcal D_1$ and $\mathcal D_2$.
We call the members of $\mathcal L_1$ outer and the members of $\mathcal L_2$ inner, and a set of groups small if it has at most $b$ groups.

\smallskip\noindent
Step 1: the first stage.
In an invocation at stage $1$ no transition has occurred, so by \cref{app:PG:scopes}(i) every nonempty leaf scope is an original scope.
An outer scope $B$ is maximal among the original scopes.
Indeed, if $C\supsetneq B$ were an original scope, then $B\cap C=B$ would be a nonempty intersection with $C\ne B$, so $B$ would be inner or small by condition (1); but $B$ is outer, $\mathcal L_1\cap\mathcal L_2=\emptyset$, and $\abs{B}\ge\ell_1>b$.

\smallskip\noindent
Step 2: the pieces of the first stage, and the leaf scopes at the second stage.
Consider the transition out of stage $1$ of an invocation, let $B$ be a processed outer scope, and let $v$ be a child of a gate that splits $B$, with $\operatorname{scope}(v)\cap B\ne\emptyset$.
The set $\mathcal Q$ of \cref{app:PG:scopes} is empty at this point.
By \cref{app:PG:scopes}(iii) the piece $\operatorname{scope}(v)\cap B$ is $C\cap B$ for the scope $C$ of a leaf, which is an original scope by Step 1.
The piece is a proper subset of $B$ by \cref{app:PG:contexts}(i), so $C\ne B$.
By condition (1) the piece is inner or small, and it belongs to the second family in the definition of $\mathcal R$.
In particular it is not outer.

Now consider an invocation at stage $2$.
Its chain contains one transition, out of stage $1$, and at this transition all leaves with outer scopes were replaced.
By \cref{app:PG:scopes}(i) its leaves are scalars, leaves of the input with scopes in $\mathcal S\setminus\mathcal L_1$, and new leaves with pieces as just described.
So every nonempty leaf scope of an invocation at stage $2$ belongs to $\mathcal R$ and is not outer.

\smallskip\noindent
Step 3: the second stage.
Let $J\in\mathcal L_2$ be a leaf scope of the DAG of an invocation at stage $2$.
By Step 2, $J\in\mathcal L_2\cap\mathcal R$.
If a leaf scope $C$ of the same DAG satisfied $C\supsetneq J$, then $C\in\mathcal R$ and $C\ne J$, and condition (2) would give $\abs{J}=\abs{J\cap C}\le b$, which contradicts $\abs{J}\ge\ell_2>b$.
So inner scopes are maximal at stage $2$.

We show next that every $J\in\mathcal L_2\cap\mathcal R$ and every outer scope $B$ satisfy $J\subseteq B$ or $\abs{J\cap B}\le b$.
Suppose first that $J\in\mathcal S\setminus\mathcal L_1$, and that $B\cap J\ne\emptyset$.
Then $J\ne B$, and by condition (1) the set $B\cap J$ is small or inner.
If it is small we are done.
If it is inner, then $B\cap J\in\mathcal L_2\cap\mathcal R$, because it belongs to the second family of $\mathcal R$.
If moreover $B\cap J\ne J$, condition (2) for the inner scope $B\cap J$ and for $J\in\mathcal R$ gives $\abs{B\cap J}\le b$, which is impossible for an inner scope.
So $B\cap J=J$, that is, $J\subseteq B$.
Suppose now that $J=B_0\cap C$ for an outer $B_0$ and an original scope $C\ne B_0$.
If $B=B_0$, then $J\subseteq B$.
If $B\ne B_0$ and $B\cap B_0\ne\emptyset$, then $B\cap B_0$ is small or inner by condition (1), applied to $B_0$ and the original scope $B$.
If it is small, $\abs{B\cap J}\le\abs{B\cap B_0}\le b$, since $J\subseteq B_0$.
If it is an inner scope $J'=B\cap B_0$, then $J'\in\mathcal L_2\cap\mathcal R$.
Either $J'=J$, and then $J\subseteq B$; or $J'\ne J$, and condition (2) gives $\abs{J'\cap J}\le b$, where $J'\cap J=B\cap B_0\cap J=B\cap J$.
If $B\cap B_0=\emptyset$, then $B\cap J=\emptyset$.

\smallskip\noindent
Step 4: the pieces of the second stage.
Consider the transition out of stage $2$ of an invocation, let $J$ be a processed inner scope, and let $P=\operatorname{scope}(v)\cap J$ be a nonempty piece, where $v$ is a child of a gate that splits $J$.
The set $\mathcal Q$ of \cref{app:PG:scopes} consists of outer scopes, those processed at the transition out of stage $1$.
By \cref{app:PG:scopes}(iii), $P=Q'\cap J$, where $Q'$ is the scope of a leaf of the DAG at stage $2$ or an outer scope.
The piece is a proper subset of $J$ by \cref{app:PG:contexts}(i).
If $Q'$ is a leaf scope, it lies in $\mathcal R$ by Step 2, and $Q'\ne J$ because $P\ne J$; so $\abs{P}\le b$ by condition (2).
If $Q'$ is outer, then $J\not\subseteq Q'$ because $P\ne J$, so $\abs{P}\le b$ by Step 3.
So all new leaves of the second transition are small.

\smallskip\noindent
Step 5: a weight invariant.
For a nonempty set $C$ of groups let $w(C)=\abs{C}$ if $C$ is outer, inner or small, and $w(C)=0$ otherwise.
The weight of a parse product is the sum of $w$ over its nonempty leaf scopes.
We show that in every invocation, on a domain of $D$ groups, every parse product of its DAG has weight at least $\delta d-(d-D)$.
The parse products of $\Gamma_0$ are the input products, and their weight is the number of groups in their outer, inner and small blocks, which is at least $\delta d$ by condition (3).
At a query for a scope $B$, a parse product of $\Gamma_\lambda$ corresponds to a parse product of the DAG with the factor on $B$ replaced by a scalar, by \cref{app:PG:filter}(iv).
Its weight is smaller by $w(B)\le\abs{B}$, and the domain loses $\abs{B}$ groups.
At a transition, by \cref{app:PG:substitution}(iv) and \cref{app:PG:onescope}(iv), a parse product of the new DAG arises from a parse product of the old one by replacing each factor with a processed scope $B$ by scalars and by leaves on the pieces $\operatorname{scope}(v)\cap B$ of one splitting gate.
These pieces partition $B$ by \cref{app:PG:contexts}(i), and they are inner or small by Steps 2 and 4.
So their weights add up to $\abs{B}=w(B)$, and the weight does not change.

\smallskip\noindent
Step 6: the terminal lists.
In an invocation at stage $3$ no leaf scope is outer or inner.
The outer leaves were replaced at the first transition and no outer piece arises, by Step 2.
The inner leaves that are present at stage $2$ were replaced at the second transition, queries create no leaves, and the pieces of the second transition are small by Step 4, hence not inner.
So at stage $3$ a leaf scope $C$ has $w(C)>0$ only if $C$ is small.
By Step 5 the small blocks of every parse product cover at least $\delta d-(d-D)$ groups.
Above the cutoff $d-D<\tau d\le\delta d/4$, so they cover at least $\frac34\delta d\ge(\delta/2)D$ groups.
The scopes lie in original scopes, by \cref{app:PG:scopes}(i), so they have at most $h$ groups, and
\[
\frac hD\le\frac{1-\eta}{1-\tau}\le\frac{1-\eta}{1-\eta/4}\le1-\frac\eta2 .
\]
So \cref{app:PG:terminal-all} applies with $\theta=\delta/2$ and $\eta/2$ in place of $\eta$, and a list of $M$ products costs $(M+2)^{O_{p,b,\eta,\delta}(1)}\,\poly(D,\log(2m))\,m^{(1-\epsilon_1)D}$.

\smallskip\noindent
Step 7: correctness and cost.
By Steps 1 and 3 the hypothesis of \cref{app:PG:staged} holds.
Its exponent is
\[
E=1+\Bigl(1+\frac d{\ell_1}\Bigr)+2\Bigl(1+\frac d{\ell_2}\Bigr)\le4\Bigl(1+\frac d{\ell_1}+\frac d{\ell_2}\Bigr).
\]
By \cref{app:PG:staged}(i) and Step 6 the first invocation is a correct zero test with witness for $F$.
By \cref{app:PG:staged} the recursion costs at most $A^{2c_1E}\,\poly(\log(2m))\,(m^h+m^{(1-\tau)d})$, plus at most $A^{c_1E}$ terminal tests on lists of at most $A^{c_1E}$ products, each of which costs at most $A^{O(E)}\,\poly(\log(2m))\,m^{(1-\epsilon_1)d}$ by Step 6.
This is \eqref{eq:PG:twolevel-time} with $\epsilon=\min(\tau,\epsilon_1)$.

If $\ell_1,\ell_2\to\infty$, then $1+d/\ell_1+d/\ell_2=o(d)$.
For $N\le d^{\gamma}$, with the constant $\gamma$ of \cref{src:10.1:cor1}, we use that corollary directly, and otherwise $A\le(N+2)^{1+1/\gamma}$.
\end{proof}

\begin{example}\label{app:PG:ex-parabola}
Let $q$ be an odd prime power, and index the $d=q^3$ groups by the triples $(x,y,z)\in\F_q^3$.
The cell of a point $(x,y)$ of the plane $\F_q^2$ is the set of the $q$ groups $(x,y,z)$, $z\in\F_q$.
For each of the $q+1$ classes of parallel lines of the plane, take the partition of the groups into the $q$ unions of the cells of the points of one line of the class; these blocks have $q^2$ groups.
Take also the partition into the sets
\[
P_{r,z}=\{(x,x^2+r,z):x\in\F_q\},\qquad r,z\in\F_q ,
\]
of $q$ groups each.
Let the outer scopes be the blocks of the line partitions, let the inner scopes be the cells and the sets $P_{r,z}$, and let $b=2$.

Two blocks of line partitions of different classes meet in one cell, and two blocks of the same class are disjoint.
A line of the plane meets the parabola $y=x^2+r$ in at most two points, so a block of a line partition meets a set $P_{r,z}$ in at most two groups.
This is condition (1) of \cref{app:PG:def-twolevel}.
The family $\mathcal R$ consists of the cells, the sets $P_{r,z}$, and sets of at most two groups.
Two distinct cells are disjoint, two distinct sets $P_{r,z}$ are disjoint, and a cell meets a set $P_{r,z}$ in at most one group, which gives condition (2).
Every block is outer or inner, so condition (3) holds with $\delta=1$, and the list is admissible with $\eta=1/2$.
\Cref{app:PG:twolevel} applies with $\ell_1=q^2$ and $\ell_2=q$, and gives the exponent $O(1+q+q^2)=O(q^2)=o(d)$.
\Cref{app:PG:height} applies as well, with $b=2$: the members of the closure larger than $2$ are the blocks of the line partitions and the sets $P_{r,z}$, of rank $1$, and the cells, of rank $2$; a set $P_{r,z}$ lies in no block of a line partition, because a parabola is not contained in a line.
So $H=2$, $\ell_1=\ell_2=q$, and $E=O(q^2)$.

The exponent of \cref{app:PG:twolevel-product} is of the order of $(1+q)(1+q^2)$, which is of the order of $d$, so that proposition gives no sublinear term exponent here.
For a fixed $b<q$, the outer blocks do not satisfy hypothesis (1) of \cref{app:PG:span}, since two of them meet in $q$ groups, and without them the line partitions have no designated or small blocks.
The list also has no common fixed positive fractional margin.
Let $w\in[-1/2,1/2]^d$ have sum zero, and let $W_{x,y}$ be its sum over the cell of $(x,y)$, so that $\abs{W_{x,y}}\le q/2$ and the $W_{x,y}$ add up to zero.
Every point of the plane lies on $q+1$ lines, and two distinct points lie on exactly one line.
Hence the sum over all lines $L$ of the plane of $(\sum_{(x,y)\in L}W_{x,y})^2$ is
\[
(q+1)\sum W_{x,y}^2+\sum_{(x,y)\ne(x',y')}W_{x,y}W_{x',y'}=q\sum W_{x,y}^2+\Bigl(\sum W_{x,y}\Bigr)^2\le q\cdot q^2\cdot\frac{q^2}{4}=\frac{q^5}{4} .
\]
Some class of parallel lines contributes at most $q^5/(4(q+1))$ to this sum, and by the Cauchy--Schwarz inequality over its $q$ blocks the margin of its partition is at most $\sqrt{q\cdot q^5/(4(q+1))}\le q^{5/2}/2=o(d)$.
The partition into the sets $P_{r,z}$ splits every cell, so the cells cannot be treated as single groups of a larger alphabet.
The example separates these particular premises, and not necessarily every earlier algorithm.
\end{example}

\begin{remark}\label{app:PG:rem-checks}
The constructions of this appendix were checked by computer on small instances, with exact arithmetic over prime fields.
In these checks the terminal decision was made by dense evaluation, and no proof of this appendix uses them.
The programs are in the certificate archives under \texttt{/home/claude/supp\_src/}.
\begin{enumerate}[label=(\alph*)]
\item In \texttt{29\_round67\_sources}, the program \texttt{continuation\_round67\_linear\_hypergraph.py} checks the recursion of \cref{app:PG:linear} on the affine planes of orders $2$ and $3$, over $\F_2$, $\F_3$, $\F_5$; $84$ inputs, with $1{,}375$ recursive calls, $1{,}291$ span queries, $406$ early witnesses and $1{,}401$ projections, compared with dense evaluation of the coefficients.
\item In \texttt{29\_round68\_sources}, the program \texttt{continuation\_round68\_bounded\_overlap\_mcz.py} checks the recursion of \cref{app:PG:span} on $90$ instances with eight groups, designated scopes that overlap in two groups and further scopes of three groups, over $\F_2$, $\F_3$, $\F_5$; $289$ recursive calls, $199$ span queries, $82$ projections and $30$ early witnesses; and $2{,}400$ exact checks of the inequality of \cref{app:PG:terminal}(i).
\item In \texttt{29\_round69\_sources}, the program \texttt{continuation\_round69\_twolevel\_mcz.py} checks the two levels of \cref{app:PG:twolevel-product} on the cube with eight groups, with the six faces as outer and the twelve edges as inner scopes; $48$ examples over $\F_2$, $\F_3$, $\F_5$.
\item In \texttt{29\_round70\_sources}, the programs \texttt{continuation\_round70\_formula\_fragmentation.py} and \texttt{continuation\_round70\_compressed\_mcz.py} check the recursion in stages on formulas with heights two and three, $72$ examples on six and eight groups over $\F_2$, $\F_3$, $\F_5$, and $3{,}072$ coefficients of fragmentations compared with an independent expansion; and $72$ cases of the two levels on formulas.
\item In \texttt{29\_round71\_sources}, the program \texttt{continuation\_round71\_dag\_fragmentation.py} checks the operations of \cref{app:PG:dag} with shared sum and product gates, $64$ instances on six and eight groups over $\F_2$, $\F_3$, $\F_5$, $\F_7$, with $970$ projections and $227$ early witnesses; and $4{,}096$ coefficients of a fragmentation in which several contexts meet at one splitting gate, compared with an independent expansion.
\item In \texttt{30\_round79\_sources}, the program \texttt{continuation\_round79\_scope\_rounding\_audit.py} checks the identity of \cref{app:PG:rounding-identity} for $60$ products over four prime fields, with $301$ rounded products and $19{,}575$ coefficients.
\end{enumerate}
These checks confirm the identities and the decisions on the instances tested.
They say nothing about the running times, and they were not rerun for this appendix.
\end{remark}

\section{Further regimes for mixed-cut zero testing: complete proofs}\label{sec:app:PH}

\Cref{tab:S15a:regimes} in \cref{sec:src:10} lists five further conditions on the scopes under which mixed-cut sums have zero tests with witness.
The table states these regimes without proof.
This appendix gives exact statements and complete proofs for the first, the third and the fourth row of the table.
The second row is proved in \cref{sec:app:PF}, and the fifth row in \cref{sec:app:PG}.

\Cref{sec:app:PH1} treats the first row, which concerns small or compatible block cuts and cut families in a bounded number of Hamming balls.
It also proves a related result on cuts near a supplied template, the result that is mentioned after \cref{src:10.4:thm1}.
\Cref{sec:app:PH2} treats the third and the fourth row.

We use the vocabulary of \cref{sec:src:8,sec:src:10}.
The input is a mixed-cut sum $F=\sum_{a=1}^{N}\prod_{B\in\pi_a}f_{a,B}$ in the sense of \cref{src:8:def1}, on $d$ groups of alphabet $[m]$, with explicitly supplied factor tables.
A zero test with witness decides whether $F=0$ and, when $F\neq0$, returns a coordinate $u$ of the original input with $F[u]\neq0$.
For integer inputs and a prime $p$, an exact quotient is a coefficient circuit for $F/p$ in the sense of \cref{sec:src:8}, constructed when all entries of $F$ are divisible by $p$.

\subsection{Compatible block cuts and cuts near a template}\label{sec:app:PH1}

This subsection has two parts.
\Cref{app:PH1:compatible} proves the first row of \cref{tab:S15a:regimes}.
Its method reads the coordinates in one order that is common to all terms.
A sum of partition products then becomes a product of matrices, with one matrix for each coordinate and each of its values, and the test follows the row vectors that the prefixes of the order produce.
The method needs an order under which every term is described by few numbers after every prefix.
\Cref{sec:app:PH1:templates} proves a result of a different kind.
It concerns a mixed family of partitions, some with many small blocks and some close to one of a few supplied sets of groups, which are called templates.
Its method is the contraction with the folded rank condensers of \cref{sec:src:10.3}.

\subsubsection{Tests along a common order of the coordinates}
\label{app:PH1:compatible}\label{sec:app:PH1:order}

The first row of \cref{tab:S15a:regimes} names small or compatible block cuts, including bounded Hamming neighborhoods.
Its statements are the following.
\Cref{app:PH1:thm2} treats bipartitions that are pairwise compatible, or compatible up to a few groups.
\Cref{app:PH1:cor3} treats bipartitions that lie in a bounded number of Hamming balls.
\Cref{app:PH1:thm3} treats partitions whose blocks have at most two or at most three groups, or sizes in $\{1,2,4\}$ or in $\{1,3,5\}$.
\Cref{app:PH1:thm4} treats partitions that have many small blocks next to arbitrary large ones.
In each of these results the number of terms enters the cost with a constant exponent.

All of them except \cref{app:PH1:cor3} rest on three tools, which we develop before the statements.
The first tool writes a tensor as a product of matrices along an order of its coordinates.
The size of such a product is measured by its width, and the width bounds the rank of the tensor across every prefix of the order.
The second tool is a zero test that follows a basis of the row vectors reached by the prefixes.
The basis consists of rows that are reached by tuples of values of the input coordinates, so a nonzero value at the end is a nonzero coefficient.
The third tool constructs the quotient by a prime $p$ along the same order, for integer inputs.
The cost of the second and of the third tool is the width, raised to the exponent of matrix multiplication.
The later parts of this subsubsection construct orders of small width.

Throughout, $\omega$ denotes a constant with $\omega>2$ such that two $n\times n$ matrices over the ring in question can be multiplied with $O(n^{\omega})$ ring operations.
We call such a number an available exponent.
The exponent $\omega_0=\log_27$ of Strassen's algorithm \cite{Str69} is available over every commutative ring, because that algorithm uses no division.

\begin{definition}\label{app:PH1:def1}
Let $k$ be a commutative ring, and let $F$ be a tensor over $k$ on the coordinates $1,\dots,\ell$, where coordinate $i$ has the alphabet $[a_i]$.
An ordered linear representation of $F$ consists of integers $w_0,\dots,w_\ell\ge1$, a row vector $\phi\in k^{w_0}$, a column vector $\psi\in k^{w_\ell}$, and a matrix $M_i(u)\in k^{w_{i-1}\times w_i}$ for every position $1\le i\le\ell$ and every value $u\in[a_i]$, such that
\[
F[u_1,\dots,u_\ell]=\phi\,M_1(u_1)\,M_2(u_2)\cdots M_\ell(u_\ell)\,\psi
\]
for all tuples $(u_1,\dots,u_\ell)$.
We call $w_i$ the width at position $i$ and $W=\max_iw_i$ the width of the representation.
For $0\le i\le\ell$ and a tuple $u=(u_1,\dots,u_i)$ of values of the first $i$ coordinates, the row vector
\[
\rho_i(u)=\phi\,M_1(u_1)\cdots M_i(u_i)\in k^{w_i}
\]
is called the prefix row of $u$.
For a tuple $z=(z_{i+1},\dots,z_\ell)$ of values of the other coordinates, the column vector
\[
\chi_i(z)=M_{i+1}(z_{i+1})\cdots M_\ell(z_\ell)\,\psi\in k^{w_i}
\]
is called the suffix column of $z$.
Thus $F[u,z]=\rho_i(u)\,\chi_i(z)$.
When $k$ is a field, the span $V_i\subseteq k^{w_i}$ of all prefix rows at position $i$ is called the reachable row space at position $i$.
\end{definition}

A product $F[u]=\prod_ig_i[u_i]$ of tables on single coordinates has a representation of width one, with the $1\times1$ matrices $M_i(u)=(g_i[u])$.
A sum of $N$ such products has a representation of width $N$, with diagonal matrices.
For a general partition product the matrices must remember, at a position in the middle of a block, the values of the coordinates of the block that were already read.
The next lemma does this in the simplest way, with states that are tuples of labels.
It needs no factorization of the tables and no division, so it works over the integers as well as over a field.

For a partition $\pi$ of a set of coordinates and a subset $S$ of the coordinates we put
\[
C_\pi(S)=\sum_{B\in\pi}\min\bigl(\abs{B\cap S},\abs{B\setminus S}\bigr),
\]
and we call this number the crossing exponent of $\pi$ at $S$.
For a bipartition $\pi=\{A,A^c\}$ we also write $C_A(S)$.
It is the quantity $r_{\pi,j}$ of \cref{src:10.3:cor1}, taken at the set $S$.

\begin{lemma}\label{app:PH1:lem1}
Let $k$ be a commutative ring, and let $F=\sum_{a=1}^{N}\prod_{B\in\pi_a}f_{a,B}$ be a mixed-cut sum over $k$ on $\ell$ coordinates of common alphabet $[v]$, where $\pi_1,\dots,\pi_N$ are partitions of the set of coordinates.
Fix an order of the coordinates, and let $S_i$ be the set of the first $i$ coordinates.
Then $F$ has an ordered linear representation over $k$ along this order with the widths
\[
w_i=\sum_{a=1}^{N}v^{\,C_{\pi_a}(S_i)},\qquad 0\le i\le\ell .
\]
All entries of $\phi$ and $\psi$ are equal to one, and every entry of a matrix $M_i(u)$ is $0$, $1$, or an entry of one of the tables $f_{a,B}$.
The entries of the prefix rows and of the suffix columns are given by \eqref{eq:PH1:prefix-entries} and \eqref{eq:PH1:suffix-entries} below.
\end{lemma}

\begin{proof}
We describe the representation of one term and take the direct sum over the terms.

Local states.
Fix a term $a$, a block $B\in\pi_a$ and a position $i$.
Put $j=\abs{B\cap S_i}$ and $t=\floor{\abs{B}/2}$.
We say that $B$ is before its midpoint at position $i$ if $j\le t$, and after its midpoint if $j>t$.
The set $\Xi_{B,i}$ of local states of $B$ at position $i$ is $[v]^{B\cap S_i}$ in the first case and $[v]^{B\setminus S_i}$ in the second.
So a local state is the tuple of the labels of $B$ that were read, as long as at most half of $B$ was read, and afterwards it is a tuple of labels for the part of $B$ that is still unread.
In the first case $j\le\abs{B}-j$, and in the second case $\abs{B}-j<j$.
Hence
\[
\abs{\Xi_{B,i}}=v^{\min(j,\abs{B}-j)}=v^{\min(\abs{B\cap S_i},\abs{B\setminus S_i})} .
\]
For tuples $x\in[v]^{B\cap S_i}$ and $z\in[v]^{B\setminus S_i}$ we define a row vector $\rho_{B,i}(x)$ and a column vector $\chi_{B,i}(z)$, both indexed by $\Xi_{B,i}$.
If $B$ is before its midpoint, their entries at a state $\xi$ are
\[
\rho_{B,i}(x)[\xi]=[\xi=x],\qquad\chi_{B,i}(z)[\xi]=f_{a,B}[\xi,z] ,
\]
where $[\xi=x]$ is $1$ if $\xi=x$ and $0$ otherwise.
If $B$ is after its midpoint, they are
\[
\rho_{B,i}(x)[\xi]=f_{a,B}[x,\xi],\qquad\chi_{B,i}(z)[\xi]=[\xi=z] .
\]
In both cases
\begin{equation}\label{eq:PH1:local-product}
\rho_{B,i}(x)\,\chi_{B,i}(z)=f_{a,B}[x,z] .
\end{equation}
At $i=0$ every block is before its midpoint and has the empty tuple as its only state.
At $i=\ell$ every block is after its midpoint, since $\abs{B}>\floor{\abs{B}/2}$, and again has only the empty tuple as a state.

Local transitions.
Let coordinate $i+1$ belong to the block $B$, and let $u\in[v]$.
We define a matrix $T_{B,i+1}(u)$ with rows indexed by $\Xi_{B,i}$ and columns indexed by $\Xi_{B,i+1}$.
There are three cases, with $j$ and $t$ as above.
If $j+1\le t$, the block is before its midpoint at both positions, and the transition appends the label that is read:
\[
T_{B,i+1}(u)[\xi,\xi']=[\xi'=(\xi,u)] .
\]
If $j=t$, the block passes its midpoint, and the transition inserts the entry of the table:
\[
T_{B,i+1}(u)[\xi,\xi']=f_{a,B}[\xi,u,\xi'] ,
\]
where $\xi$ is a tuple on $B\cap S_i$, the value $u$ is placed at coordinate $i+1$, and $\xi'$ is a tuple on $B\setminus S_{i+1}$.
If $j>t$, the block is after its midpoint at both positions, and the transition checks the next label of the state and removes it:
\[
T_{B,i+1}(u)[\xi,\xi']=[\xi=(u,\xi')] .
\]
In all three cases, for $x\in[v]^{B\cap S_i}$ and $z'\in[v]^{B\setminus S_{i+1}}$,
\begin{equation}\label{eq:PH1:local-step}
\rho_{B,i}(x)\,T_{B,i+1}(u)=\rho_{B,i+1}(x,u),\qquad
T_{B,i+1}(u)\,\chi_{B,i+1}(z')=\chi_{B,i}(u,z') .
\end{equation}
We check this case by case.
In the first case $\sum_{\xi}[\xi=x]\,[\xi'=(\xi,u)]=[\xi'=(x,u)]$ and $\sum_{\xi'}[\xi'=(\xi,u)]\,f_{a,B}[\xi',z']=f_{a,B}[\xi,u,z']$.
In the second case $\sum_{\xi}[\xi=x]\,f_{a,B}[\xi,u,\xi']=f_{a,B}[x,u,\xi']$ and $\sum_{\xi'}f_{a,B}[\xi,u,\xi']\,[\xi'=z']=f_{a,B}[\xi,u,z']$.
In the third case $\sum_{\xi}f_{a,B}[x,\xi]\,[\xi=(u,\xi')]=f_{a,B}[x,u,\xi']$ and $\sum_{\xi'}[\xi=(u,\xi')]\,[\xi'=z']=[\xi=(u,z')]$.
These are the entries of the right-hand sides of \eqref{eq:PH1:local-step}.

One term.
The states of the term $a$ at position $i$ are the tuples $\xi=(\xi_B)_{B\in\pi_a}$ with $\xi_B\in\Xi_{B,i}$.
Their number is $\prod_{B\in\pi_a}v^{\min(\abs{B\cap S_i},\abs{B\setminus S_i})}=v^{C_{\pi_a}(S_i)}$.
The transition of the term at position $i+1$ is the tensor product of $T_{B,i+1}(u)$, for the block $B$ that contains coordinate $i+1$, with the identity matrices on the state sets of the other blocks of $\pi_a$.
These state sets do not change from $i$ to $i+1$, because the other blocks do not contain coordinate $i+1$.

The sum.
The states of the representation at position $i$ are the pairs $(a,\xi)$ of a term and a state of this term, so $w_i=\sum_av^{C_{\pi_a}(S_i)}$.
The matrix $M_{i+1}(u)$ is block diagonal, with the transition of the term $a$ as its block for $a$.
At $i=0$ and at $i=\ell$ there is one state for each term, and $\phi$ and $\psi$ are the vectors of length $N$ with all entries one.
An entry of $M_{i+1}(u)$ is an entry of some $T_{B,i+1}(u)$ times entries of identity matrices, so it is $0$, $1$ or an entry of a table.

By \eqref{eq:PH1:local-step} and induction on $i$, upwards for the rows and downwards for the columns, the prefix rows and the suffix columns of this representation have the entries
\begin{align}
\rho_i(u)[a,\xi]&=\prod_{B\in\pi_a}\rho_{B,i}(u_{B\cap S_i})[\xi_B],\label{eq:PH1:prefix-entries}\\
\chi_i(z)[a,\xi]&=\prod_{B\in\pi_a}\chi_{B,i}(z_{B\setminus S_i})[\xi_B] .\label{eq:PH1:suffix-entries}
\end{align}
At $i=\ell$ the first formula reads $\rho_\ell(u)[a]=\prod_{B\in\pi_a}f_{a,B}[u_B]$, so $\rho_\ell(u)\,\psi=F[u]$.
This is the required identity.
\end{proof}

A term of a scalar coefficient is covered by multiplying the coefficient into one of its factors.
In the representation of \cref{app:PH1:lem1} every entry of a prefix row is, by \eqref{eq:PH1:prefix-entries}, a product of at most $\ell$ numbers, each of which is $0$, $1$ or a table entry.
A prefix row is nonzero only at states that agree with the labels read so far in all blocks that are before their midpoints.

The zero test maintains a basis of the reachable row space and must choose this basis among given rows.
We take the linear algebra for this from \cref{src:12.1}.

\begin{lemma}\label{app:PH1:lem2}
Let $k$ be a field and let $\omega$ be an available exponent over $k$.
For an $a\times b$ matrix $Y$ over $k$ one can deterministically find, with $O\bigl((a+b)\,b^{\omega-1}\bigr)$ field operations, a set $I$ of row indices such that the rows of $Y$ with index in $I$ are linearly independent, and a matrix $C$ with $Y=C\,Y[I,{:}]$.
Here $Y[I,{:}]$ denotes the submatrix of the rows in $I$.
\end{lemma}

\begin{proof}
For $\omega=\omega_0$ this is \cref{src:12.1} over a field, with the count of field operations that its proof gives.
That proof uses Strassen's algorithm only to multiply square blocks, and it remains valid with any algorithm for square matrices of exponent $\omega>2$ in its place.
When $a\ge b$ it bounds the number of field operations by $O(a\,b^{\omega-1})$, because the costs of the levels of its recursion form a geometric series of ratio $2^{2-\omega}<1$.
When $a<b$ it bounds this number by $O\bigl(b\,a^{\omega-1}(1+\log_2(b/a))\bigr)$.
Since $1+\log_2x\le2x^{\omega-1}$ for $x\ge1$, the second bound is $O(b^{\omega})$.
Both bounds are $O((a+b)\,b^{\omega-1})$.
\end{proof}

\begin{proposition}\label{app:PH1:prop1}
Let $k$ be a field, let $\omega$ be an available exponent over $k$, and let $F$ be given by an ordered linear representation of width $W$ over $k$, with explicitly listed matrices.
With $O\bigl((a_1+\dots+a_\ell)\,W^{\omega}\bigr)$ field operations one can deterministically compute, for every position $0\le i\le\ell$, a list $\mathcal{B}_i$ of at most $w_i$ prefix tuples whose prefix rows form a basis of the reachable row space $V_i$.
These lists have the following properties.
\begin{enumerate}[label=(\roman*)]
\item For every position $i$, the tensor $F$ is zero if and only if $F[y,z]=0$ for every $y\in\mathcal{B}_i$ and every tuple $z$ of values of the coordinates after position $i$.
\item In particular $F=0$ if and only if $\rho_\ell(y)\,\psi=0$ for every $y\in\mathcal{B}_\ell$, and if $F\neq0$, a tuple $y\in\mathcal{B}_\ell$ with $\rho_\ell(y)\,\psi\neq0$ is a witness.
\end{enumerate}
The computation of the lists up to a position $i_0$ takes $O\bigl((a_1+\dots+a_{i_0})\,W_{\le i_0}^{\omega}\bigr)$ field operations, where $W_{\le i_0}=\max_{i\le i_0}w_i$.
\end{proposition}

We call the tuples of $\mathcal{B}_i$ pivots.
They are tuples of values of the input coordinates, and this is what the phrase pivots taken from the input in \cref{tab:S15a:regimes} refers to.

\begin{proof}
We construct the lists by induction on $i$, together with the matrix $B_i$ with $r_i=\abs{\mathcal{B}_i}$ rows and $w_i$ columns whose rows are the prefix rows $\rho_i(y)$, $y\in\mathcal{B}_i$.
At $i=0$ the only prefix row is $\phi$.
If $\phi\neq0$, the list $\mathcal{B}_0$ consists of the empty tuple, and otherwise it is empty.

Suppose that $\mathcal{B}_i$ and $B_i$ are given.
For every value $u\in[a_{i+1}]$ compute the matrix $B_iM_{i+1}(u)$.
Its rows are the prefix rows $\rho_{i+1}(y,u)$ with $y\in\mathcal{B}_i$.
The rows of these $a_{i+1}$ matrices span $V_{i+1}$.
Indeed, every prefix row at position $i+1$ has the form $\rho_i(y')\,M_{i+1}(u)$ for a prefix tuple $y'$ and a value $u$, the row $\rho_i(y')$ is a linear combination of the rows of $B_i$, and multiplication by the fixed matrix $M_{i+1}(u)$ is linear.
Stack the $a_{i+1}$ matrices into one matrix $Y_{i+1}$ with $a_{i+1}r_i$ rows and $w_{i+1}$ columns, and apply \cref{app:PH1:lem2} to it.
The selected rows are independent and span the row space of $Y_{i+1}$, which is $V_{i+1}$.
Each of them is the prefix row of a tuple $(y,u)$ with $y\in\mathcal{B}_i$, and these tuples form $\mathcal{B}_{i+1}$.
Their number is $\dim V_{i+1}\le w_{i+1}$.

A product $B_iM_{i+1}(u)$ of matrices with at most $W$ rows and columns costs $O(W^{\omega})$ operations after padding to squares.
The selection costs $O\bigl((a_{i+1}r_i+w_{i+1})\,w_{i+1}^{\omega-1}\bigr)=O(a_{i+1}W^{\omega})$ operations.
Summing over the positions gives the two bounds on the cost.

For (i), fix a position $i$ and a tuple $z$ of values of the later coordinates.
By \cref{app:PH1:def1} we have $F[u,z]=\rho_i(u)\,\chi_i(z)$ for every prefix tuple $u$, and $x\mapsto x\,\chi_i(z)$ is a linear functional on $k^{w_i}$.
If it vanishes on the rows $\rho_i(y)$ with $y\in\mathcal{B}_i$, it vanishes on their span $V_i$, hence on every prefix row.
So $F=0$ as soon as $F[y,z]=0$ for all $y\in\mathcal{B}_i$ and all $z$, and the converse is trivial.
Part (ii) is the case $i=\ell$, where the only tuple $z$ is empty and $F[y]=\rho_\ell(y)\,\psi$.
\end{proof}

Part (i) allows the propagation to stop at any position.
The remaining coordinates are then enumerated, and no row space is computed at the later positions, where the widths may be large.
For partition products the two versions of the test have the following costs.

\begin{corollary}\label{app:PH1:cor1}
Let $k$ be a field, $\omega$ an available exponent over $k$, and $F$ a sum of $N$ partition products over $k$ on $\ell$ coordinates of alphabet $[v]$, given by its tables.
Fix an order of the coordinates and put $W_i=\sum_av^{C_{\pi_a}(S_i)}$, $W=\max_{i\le\ell}W_i$ and $W_{\le i_0}=\max_{i\le i_0}W_i$.
\begin{enumerate}[label=(\roman*)]
\item There is a deterministic zero test with witness that uses $O(\ell^2\,v\,W^{\omega})$ operations, in addition to reading the tables.
\item For every position $i_0$ there is a deterministic zero test with witness that uses
\[
O\bigl(i_0\,\ell\,v\,W_{\le i_0}^{\omega}+N\,\ell\,W_{i_0}\,v^{\ell-i_0}\bigr)
\]
operations, in addition to reading the tables.
\end{enumerate}
\end{corollary}

\begin{proof}
Take the representation of \cref{app:PH1:lem1}.
The matrix $M_i(u)$ is block diagonal, and its blocks have at most $W_{i-1}W_i$ entries in total.
Each entry is found with $O(\ell)$ comparisons of labels and one look at a table.
Listing the matrices up to position $i_0$ therefore costs $O(i_0\,\ell\,v\,W_{\le i_0}^2)$ operations, and \cref{app:PH1:prop1} then computes the lists $\mathcal{B}_i$ for $i\le i_0$ with $O(i_0\,v\,W_{\le i_0}^{\omega})$ operations.
For (i) take $i_0=\ell$ and use \cref{app:PH1:prop1}(ii).
For (ii) evaluate $F[y,z]$ for the at most $W_{i_0}$ tuples $y\in\mathcal{B}_{i_0}$ and all $v^{\ell-i_0}$ tuples $z$, directly from the tables.
One evaluation is a sum of $N$ products of at most $\ell$ table entries.
A nonzero value is a witness, and if all values vanish then $F=0$ by \cref{app:PH1:prop1}(i).
\end{proof}

\begin{remark}\label{app:PH1:rem1}
The flattening of $F$ across the set $S_i$ of the first $i$ coordinates is the product of the matrix whose rows are the prefix rows $\rho_i(u)$ and the matrix whose columns are the suffix columns $\chi_i(z)$.
So the rank of this flattening is at most $\dim V_i$, and $\dim V_i\le w_i$.
The cost of the test is stated through the widths of the representation that is supplied.
For the representation of \cref{app:PH1:lem1} the width is the sum of the widths of the single terms, and the reachable row space projects onto the reachable row space of every single term.
Its dimension is therefore at least the largest of their dimensions, whatever the rank of the flattening of $F$ is.
The widths are small only if the order suits every term, that is, if the crossing exponents $C_{\pi_a}(S_i)$ are small for all terms at every prefix that is read.
A bound on the ranks of the flattenings of $F$ alone does not give this.
This is the sense in which the method uses a compatible order, as \cref{tab:S15a:regimes} says.
\end{remark}

We turn to integer inputs.
The zero test modulo a prime $p$ is \cref{app:PH1:prop1} over $\F_p$.
When it accepts, we want a circuit for the quotient $F/p$.
As in \cref{src:8.1} the entries may be scalar DAGs, whose values are never written out.
The construction keeps, at every position, the integer prefix rows of the pivots and an identity over the integers that expresses all prefix rows through them up to a multiple of $p$.
The identity is an identity of polynomials, so that the exponentially many prefix tuples are never listed.

\begin{theorem}\label{app:PH1:thm1}
Let $p$ be a prime, and let $F$ be an integer tensor on the coordinates $1,\dots,\ell$ that is given by an ordered linear representation over $\Z$ of width $W$.
The entries of $\phi$, $\psi$ and of the matrices $M_i(u)$ may be supplied as division-free scalar integer DAGs.
Let $\omega$ be an exponent that is available both over $\F_p$ and over $\Z$, where a matrix product over $\Z$ is counted by the number of its arithmetic gates.
There is a deterministic algorithm that either returns a tuple $u$ with $F[u]\not\equiv0\pmod p$, or constructs a division-free integer circuit for the set-multilinear polynomial
\[
\sum_{u}\frac{F[u]}{p}\prod_{i=1}^{\ell}x_{i,u_i} .
\]
Its cost is $O\bigl((a_1+\dots+a_\ell)\,W^{\omega}\bigr)$ field operations and operations on scalar DAGs, in addition to reading the representation.
Arithmetic on residues and on node addresses has ordinary polynomial bit overhead, and no bound on the expanded heights of the integers is assumed.
With Strassen's algorithm the cost is $O\bigl((a_1+\dots+a_\ell)\,W^{\log_27}\bigr)$.
\end{theorem}

\begin{proof}
For an integer object $X$ we write $\overline{X}$ for its residue modulo $p$.

Step 1: scalars.
Every node $z$ of a division-free scalar integer DAG is annotated with its residue $r_z\in\{0,\dots,p-1\}$ and with a node $q_z$ of a new DAG such that $z=p\,q_z+r_z$, as in Step~1 of the proof of \cref{src:8.1}.
For a product of nodes $x=p\,q_x+r_x$ and $y=p\,q_y+r_y$ the new node is
\[
q_{xy}=p\,q_xq_y+r_xq_y+r_yq_x+\frac{r_xr_y-r_{xy}}{p} ,
\]
and the last term is an explicit integer, computed on bounded residues.
Sums and differences are handled in the same way.
The annotations are kept for all nodes that the algorithm creates, with sharing, at a constant number of new nodes for each arithmetic operation.
A node with $r_z=0$ thus comes with a node that computes $z/p$.

Step 2: the invariant.
For $0\le i\le\ell$ let
\[
G_i=\sum_{u}\rho_i(u)\prod_{j\le i}x_{j,u_j} ,
\]
where $u$ runs over the tuples of values of the first $i$ coordinates.
It is a row vector of length $w_i$ whose entries are polynomials.
We never write down its coefficients.
Since $\rho_{i+1}(u,u')=\rho_i(u)\,M_{i+1}(u')$, these vectors satisfy
\begin{equation}\label{eq:PH1:G-step}
G_{i+1}=\sum_{u'\in[a_{i+1}]}x_{i+1,u'}\;G_i\,M_{i+1}(u') ,\qquad G_0=\phi ,
\end{equation}
and the polynomial of $F$ is $\sum_uF[u]\prod_ix_{i,u_i}=G_\ell\,\psi$.

At every position $i$ the algorithm holds a list $\mathcal{B}_i$ of $r_i$ prefix tuples such that the residues $\overline{\rho_i(y)}$, $y\in\mathcal{B}_i$, form a basis of the reachable row space of the reduced representation over $\F_p$.
It holds the integer matrix $B_i$ with the rows $\rho_i(y)$, $y\in\mathcal{B}_i$; these are the integer rows themselves and not lifts of their residues, and their entries are scalar DAG nodes.
It also holds circuits for a row vector $H_i$ of $r_i$ polynomials and a row vector $D_i$ of $w_i$ polynomials, all set-multilinear in the variables of the first $i$ coordinates, such that
\begin{equation}\label{eq:PH1:invariant}
G_i=H_i\,B_i+p\,D_i
\end{equation}
holds over the integers.

At $i=0$, if $\overline{\phi}\neq0$ we take the empty tuple as the only pivot, $B_0=\phi$, $H_0=1$ and $D_0=0$.
If $\overline{\phi}=0$ the list is empty, $H_0$ has no entries, and $D_0=\phi/p$ is formed entry by entry with Step~1.

Step 3: one position.
Suppose that the data at position $i$ are given.
For every $u\in[a_{i+1}]$ compute the integer matrix $Y_u=B_i\,M_{i+1}(u)$, as a matrix of scalar DAG nodes, by a matrix product over $\Z$.
Its rows are the prefix rows $\rho_{i+1}(y,u)$, $y\in\mathcal{B}_i$.
As in the proof of \cref{app:PH1:prop1}, the residues of the rows of all $Y_u$ span the reachable row space at position $i+1$ over $\F_p$.
Apply \cref{app:PH1:lem2} over $\F_p$ to the stack of the residue matrices $\overline{Y_u}$.
It selects independent rows, which are residues of prefix rows of tuples $(y,u)$; these tuples form $\mathcal{B}_{i+1}$, and the corresponding integer rows of the matrices $Y_u$ form $B_{i+1}$.
It also returns coordinates, that is, matrices over $\F_p$ whose canonical integer lifts $C_u$, with entries in $\{0,\dots,p-1\}$, satisfy
\[
\overline{Y_u}=\overline{C_u}\;\overline{B_{i+1}}\qquad\text{for every }u\in[a_{i+1}] .
\]
Compute the integer matrix $C_uB_{i+1}$ by a matrix product over $\Z$.
All entries of $Y_u-C_uB_{i+1}$ have residue zero, so Step~1 provides the integer matrix
\[
E_u=\frac{B_i\,M_{i+1}(u)-C_u\,B_{i+1}}{p} .
\]
Now define
\begin{equation}\label{eq:PH1:update}
H_{i+1}=\sum_{u}x_{i+1,u}\,H_i\,C_u ,\qquad
D_{i+1}=\sum_{u}x_{i+1,u}\,\bigl(H_i\,E_u+D_i\,M_{i+1}(u)\bigr) .
\end{equation}
Then \eqref{eq:PH1:invariant} holds at position $i+1$.
Indeed, by \eqref{eq:PH1:invariant} at position $i$ and the definition of $E_u$,
\[
G_i\,M_{i+1}(u)=H_i\,B_i\,M_{i+1}(u)+p\,D_i\,M_{i+1}(u)
=H_i\,C_u\,B_{i+1}+p\,\bigl(H_i\,E_u+D_i\,M_{i+1}(u)\bigr) ,
\]
and multiplying by $x_{i+1,u}$ and summing over $u$ gives $G_{i+1}=H_{i+1}B_{i+1}+p\,D_{i+1}$ by \eqref{eq:PH1:G-step}.
The formulas \eqref{eq:PH1:update} are circuits with shared subexpressions.
Each gate multiplies a variable of coordinate $i+1$ with polynomials in the variables of the earlier coordinates, or multiplies a polynomial by a scalar, so the circuits are set-multilinear and free of divisions.
The argument also covers $r_i=0$.
Then there are no candidate rows, the list $\mathcal{B}_{i+1}$ is empty, and only the second formula of \eqref{eq:PH1:update} remains, in the form $D_{i+1}=\sum_ux_{i+1,u}D_iM_{i+1}(u)$.

Step 4: the end.
At $i=\ell$ the invariant gives
\[
\sum_uF[u]\prod_ix_{i,u_i}=G_\ell\,\psi=H_\ell\,(B_\ell\,\psi)+p\,D_\ell\,\psi .
\]
The entries of the integer column $B_\ell\psi$ are the coefficients $F[y]$, $y\in\mathcal{B}_\ell$.
If one of them is nonzero modulo $p$, the tuple $y$ is the witness.
If all of them vanish modulo $p$, then $F\equiv0\pmod p$ by \cref{app:PH1:prop1}(ii), applied over $\F_p$.
In that case let $z=B_\ell\psi/p$ be the column of the scalar quotients given by Step~1.
The circuit
\[
H_\ell\,z+D_\ell\,\psi
\]
computes the polynomial of $F/p$, and this holds over the integers, as an identity and not only modulo $p$.

Step 5: the cost.
At position $i+1$ there are $2a_{i+1}$ matrix products over $\Z$ of matrices with at most $W$ rows and columns, which cost $O(a_{i+1}W^{\omega})$ gates, and the residues of all new nodes are obtained along the way.
The selection over $\F_p$ acts on a matrix with $a_{i+1}r_i$ rows and $w_{i+1}$ columns and costs $O(a_{i+1}W^{\omega})$ field operations by \cref{app:PH1:lem2}.
The entries of the matrices $E_u$ cost $O(a_{i+1}W^2)$ further nodes.
The products of a row vector of polynomials with a scalar matrix in \eqref{eq:PH1:update} need $O(a_{i+1}W^2)$ circuit gates.
The final step needs $O(W)$ gates.
Summing over the positions gives $O\bigl((a_1+\dots+a_\ell)W^{\omega}\bigr)$.
No step expands an integer, so the bound does not depend on the expanded heights.
\end{proof}

The construction can also stop at a position $i_0$, as the zero test can.
The quotient is then assembled from the data at position $i_0$ and from the coefficients of $F$ on the grid of pivots and later tuples.
For this one needs the polynomials that continue the product from every state at position $i_0$.

\begin{proposition}\label{app:PH1:prop2}
In the setting of \cref{app:PH1:thm1}, let $0\le i_0\le\ell$, and run the construction of its proof up to position $i_0$.
Let $r=\abs{\mathcal{B}_{i_0}}$, and let
\[
U=\sum_{z}\chi_{i_0}(z)\prod_{j>i_0}x_{j,z_j}
\]
be the column of $w_{i_0}$ polynomials in the variables of the coordinates after $i_0$, where $z$ runs over the tuples of values of these coordinates.
Suppose that a division-free integer circuit with $C_S$ gates computes all entries of $U$.
Let $C_{\mathrm{eval}}$ bound the cost of computing one coefficient $F[u]$ as a scalar DAG node, together with its residue, its monomial and, when the residue is zero, its quotient by $p$.
Then
\[
O\Bigl(C_S+r\,\prod_{j>i_0}a_j\cdot C_{\mathrm{eval}}+w_{i_0}+r\Bigr)
\]
further operations either find a tuple $u$ with $F[u]\not\equiv0\pmod p$ or construct a division-free integer circuit for the polynomial of $F/p$.
The circuit is set-multilinear in the variables of the $\ell$ coordinates of the representation.
\end{proposition}

\begin{proof}
By \eqref{eq:PH1:G-step} and the definition of the suffix columns, the polynomial of $F$ is $G_{i_0}\,U$, and \eqref{eq:PH1:invariant} gives
\begin{equation}\label{eq:PH1:stop}
\sum_uF[u]\prod_ix_{i,u_i}=G_{i_0}\,U=H_{i_0}\,(B_{i_0}U)+p\,D_{i_0}\,U .
\end{equation}
Let $y_1,\dots,y_r$ be the pivots of $\mathcal{B}_{i_0}$.
The entry of the column $B_{i_0}U$ with index $j$ is the polynomial $\sum_z\rho_{i_0}(y_j)\,\chi_{i_0}(z)\prod_{j'>i_0}x_{j',z_{j'}}$, and its coefficient at $z$ is the coefficient $F[y_j,z]$ of the input.
Compute these coefficients for all $j$ and all $z$, and test their residues.
If one of them is nonzero modulo $p$, the tuple $(y_j,z)$ is a witness.
Otherwise $F\equiv0\pmod p$ by \cref{app:PH1:prop1}(i) over $\F_p$.
In that case form the polynomials
\[
K_j=\sum_z\frac{F[y_j,z]}{p}\prod_{j'>i_0}x_{j',z_{j'}} ,\qquad1\le j\le r ,
\]
by listing the divided coefficients and their monomials, and let $K$ be the column with the entries $K_j$.
Then $B_{i_0}U=p\,K$, and by \eqref{eq:PH1:stop} the circuit
\[
H_{i_0}\,K+D_{i_0}\,U
\]
computes the polynomial of $F/p$.
The entries of $H_{i_0}$ and $D_{i_0}$ are polynomials in the variables of the first $i_0$ coordinates and those of $K$ and $U$ are polynomials in the variables of the other coordinates, so the circuit is set-multilinear.
The two products of a row with a column cost $O(r+w_{i_0})$ gates.
No row space is computed after position $i_0$.
\end{proof}

\begin{corollary}\label{app:PH1:cor2}
Let $p$ be a prime, and let $F$ be a sum of $N$ partition products on $\ell$ coordinates of alphabet $[v]$, with integer tables whose entries may be scalar DAGs and with blocks of at most $h$ coordinates.
Fix an order of the coordinates and let $W_i$, $W$ and $W_{\le i_0}$ be as in \cref{app:PH1:cor1}.
Let $\omega$ be as in \cref{app:PH1:thm1}.
\begin{enumerate}[label=(\roman*)]
\item With $O(\ell^2\,v\,W^{\omega})$ field operations and operations on scalar DAGs, in addition to reading the tables, one finds a tuple $u$ with $F[u]\not\equiv0\pmod p$ or constructs a coefficient circuit for $F/p$.
\item For every position $i_0$ the same is achieved with
\[
O\bigl(i_0\,\ell\,v\,W_{\le i_0}^{\omega}+N\,\ell^2\,v^{h}+N\,\ell\,W_{i_0}\,v^{\ell-i_0}\bigr)
\]
such operations.
\end{enumerate}
The circuit has one variable $x_{j,u}$ for each of the $\ell$ coordinates $j$ and each value $u\in[v]$.
\end{corollary}

\begin{proof}
The representation of \cref{app:PH1:lem1} is defined over $\Z$, and its entries are $0$, $1$ or table entries.
Part (i) is \cref{app:PH1:thm1} for this representation, with the cost of listing the matrices as in the proof of \cref{app:PH1:cor1}.

For (ii) we apply \cref{app:PH1:prop2} and construct the column $U$.
Write $S=S_{i_0}$.
A tuple $z$ of values of the coordinates outside $S$ is a family of tuples $z_{B\setminus S}$, one for each block $B$ of $\pi_a$, and these range independently.
By \eqref{eq:PH1:suffix-entries} the entry of $U$ at a state $(a,\xi)$ therefore factorizes,
\[
U[a,\xi]=\prod_{B\in\pi_a}\Phi_{a,B}(\xi_B),\qquad
\Phi_{a,B}(\xi_B)=\sum_{z'\in[v]^{B\setminus S}}\chi_{B,i_0}(z')[\xi_B]\prod_{j\in B\setminus S}x_{j,z'_j} .
\]
If $B$ is before its midpoint at position $i_0$, the local state $\xi_B$ is a tuple on $B\cap S$ and
\[
\Phi_{a,B}(\xi_B)=\sum_{z'}f_{a,B}[\xi_B,z']\prod_{j\in B\setminus S}x_{j,z'_j}
\]
is the polynomial of the slice of the table at $\xi_B$.
The slices at the different states partition the table, so all these polynomials together have $v^{\abs{B}}$ monomials.
For a block that no coordinate of $S$ meets, there is one state and the polynomial is the full polynomial of the table.
If $B$ is after its midpoint, the local state is a tuple on $B\setminus S$ and
\[
\Phi_{a,B}(\xi_B)=\prod_{j\in B\setminus S}x_{j,\xi_{B,j}}
\]
is a single monomial, or the constant $1$ when $B\subseteq S$.
There are at most $v^{\abs{B}}$ such states.
A monomial is built with at most $\ell$ multiplications, so the local polynomials of one block cost $O(\ell\,v^{h})$ gates, and those of all blocks of all terms cost $O(N\,\ell^2\,v^{h})$ gates.
Each entry of $U$ is then a product of at most $\ell$ local polynomials on disjoint sets of variables, which costs $O(\ell\,W_{i_0})$ gates for all states.
So $C_S=O(N\ell^2v^{h}+\ell\,W_{i_0})$.
A coefficient of $F$ is a sum of $N$ products of at most $\ell$ table entries, so $C_{\mathrm{eval}}=O(N\ell)$, the monomial included.
With $r\le W_{i_0}$ and $v^{\ell-i_0}$ tuples $z$, \cref{app:PH1:prop2} gives the bound of (ii).
\end{proof}

In part (ii) no table is factorized and no basis is propagated beyond position $i_0$, so the construction of the quotient has the same exponent of the alphabet as the zero test of \cref{app:PH1:cor1}(ii).
This holds whenever the exponent $\omega$ that is used is also available over $\Z$, and Strassen's exponent always is.

We now construct orders, beginning with bipartitions.
In this part the coordinates are the $d$ groups themselves, with the alphabet $[m]$, so that $\ell=d$ and $v=m$ in the notation above.
A bipartition, or cut, is written $A\mid A^c$ with a nonempty proper subset $A$ of the groups, and its crossing exponent at a set $S$ of groups is
\[
C_A(S)=\min\bigl(\abs{A\cap S},\abs{A\setminus S}\bigr)+\min\bigl(\abs{A^c\cap S},\abs{A^c\setminus S}\bigr) .
\]
Two bipartitions $A\mid A^c$ and $B\mid B^c$ are called $k$-compatible if at least one of the four sets $A\cap B$, $A\cap B^c$, $A^c\cap B$, $A^c\cap B^c$ has at most $k$ elements.
For $k=0$ we call them compatible.
Two compatible cuts do not cross: one side of the first contains a side of the second.

The results of \cref{sec:src:8,sec:src:9} for growing degree need few distinct cuts, at most $o(\log d)$ of them in \cref{src:9.2}.
The following theorem has no bound on the number of distinct cuts.
It asks that the cuts are compatible, or compatible up to a few groups, and that no side is too large.
Its test works over every field and uses only Strassen's matrix multiplication.

\begin{theorem}\label{app:PH1:thm2}
Let $F$ be a sum of $N$ products over bipartitions of $d$ groups of alphabet $[m]$, with explicit tables over a field $k$.
Suppose that both sides of every supplied bipartition have between $d/3$ and $2d/3$ groups.
There is a deterministic zero test with witness over $k$ with the following numbers of operations.
\begin{enumerate}[label=(\roman*)]
\item If the supplied bipartitions are pairwise compatible, the test uses
\[
\poly(d)\,N^{\log_27}\,m^{(\log_27)\,d/3+O(1)}
\]
operations.
\item If the supplied bipartitions are pairwise $k$-compatible, where $k\le d/100000$, and $d\ge1000$, the test uses
\[
O\bigl(\poly(N,d)\,m^{(1-1/100)d}\bigr)
\]
operations.
A family of compatible bipartitions that approximates the input is not supplied.
\item If there is a set of at most $k\le d/1000$ groups whose deletion makes the supplied bipartitions pairwise compatible on the other groups, the test uses
\[
4^k\,\poly(N,d)+\poly(d)\,N^{\log_27}\,m^{(d/3+8k+1)\log_27+1}
\]
operations.
For $d\ge1000$ this is again $O(\poly(N,d)\,m^{(1-1/100)d})$.
The set of exceptional groups is not supplied.
\item Let the tables have integer entries, which may be given by scalar DAGs, and let $p$ be a prime.
In each of the three cases the same bound, counted in field operations and operations on scalar DAGs, suffices to find a coefficient of $F$ that is nonzero modulo $p$ or to construct a coefficient circuit for $F/p$ on the $d$ original groups.
\end{enumerate}
In all cases the exponent of the number of terms is a constant, whatever the number of distinct bipartitions is.
\end{theorem}

In (iii) the restriction of a cut $A\mid A^c$ to the groups outside a set $E$ is the cut $A\setminus E\mid A^c\setminus E$, and compatibility refers to the four intersections of sides inside the complement of $E$.

The proof constructs, in each case, one order of the groups under which every supplied cut has a crossing exponent of at most about $d/3$ at every prefix.
The representation of \cref{app:PH1:lem1} then has width about $N\,m^{d/3}$, and since $\log_27<3$ the cost of \cref{app:PH1:cor1} stays below $m^{d}$ by a fixed factor in the exponent.
For compatible cuts the smaller sides form a family of sets in which any two members are disjoint or nested, and there are at most three chains.
With one or two chains, the members of the first are read as prefixes and those of the second as suffixes.
Three chains consist of three thirds of the groups, and two of the thirds are then read alternately.
Cuts that are compatible up to a few groups are close to a family of this kind, and the crossing exponent changes by at most one when one group changes its side.

We begin with four lemmas on crossing exponents.
In them $V$ is a finite set of coordinates, complements are taken in $V$, and a prefix is the set of the first $i$ coordinates of a given order, for some $i$.

\begin{lemma}\label{app:PH1:lem3}
Let $V$ be ordered, and let $A\subseteq V$ consist of the first $\abs{A}$ or of the last $\abs{A}$ coordinates of the order.
Then $C_A(S)\le\max(\abs{A},\abs{A^c})/2$ for every prefix $S$.
\end{lemma}

\begin{proof}
Since $C_A=C_{A^c}$ we may assume that $A$ consists of the first $\abs{A}$ coordinates.
A prefix $S$ then satisfies $S\subseteq A$ or $A\subseteq S$.
In the first case $A^c\cap S$ is empty and $C_A(S)=\min(\abs{S},\abs{A}-\abs{S})\le\abs{A}/2$.
In the second case $A\setminus S$ is empty and $C_A(S)=\min(\abs{S\setminus A},\abs{A^c\setminus S})\le\abs{A^c}/2$.
\end{proof}

\begin{lemma}\label{app:PH1:lem4}
\begin{enumerate}[label=(\roman*)]
\item For subsets $A,A',S$ of $V$ we have $\abs{C_A(S)-C_{A'}(S)}\le\abs{A\triangle A'}$.
\item Let $V\subseteq V'$, let $A'$ and $S'$ be subsets of $V'$, and put $A=A'\cap V$ and $S=S'\cap V$.
Then $C_{A'}(S')\le C_A(S)+\abs{V'\setminus V}$, where the left side is computed in $V'$ and the right side in $V$.
\end{enumerate}
\end{lemma}

\begin{proof}
For (i), move one element from $A$ to its complement.
One of the two arguments of the first minimum in $C_A(S)$ decreases by one, so this minimum decreases by zero or one.
One of the two arguments of the second minimum increases by one, so it increases by zero or one.
Hence $C_A(S)$ changes by at most one, whether or not the moved element lies in $S$.
Iterating over the elements of $A\triangle A'$ gives the claim.

For (ii), the numbers $\abs{A'\cap S'}$ and $\abs{A'\setminus S'}$ exceed $\abs{A\cap S}$ and $\abs{A\setminus S}$ by nonnegative amounts whose sum is $\abs{A'\setminus V}$.
So the first minimum grows by at most $\abs{A'\setminus V}$.
In the same way the second minimum grows by at most the number of elements of $V'\setminus V$ outside $A'$.
\end{proof}

\begin{lemma}\label{app:PH1:lem5}
Let $P_1,P_2,P_3$ be a partition of $V$, and put $c_0=\max\bigl(1,\bigl\lvert\abs{P_2}-\abs{P_3}\bigr\rvert\bigr)$.
Order $V$ as follows.
Read the elements of $P_2\cup P_3$ first, taking alternately one element of $P_2$ and one of $P_3$ as long as both have unread elements, and then the rest of $P_2\cup P_3$.
Read the elements of $P_1$ last.
Then for $i=1,2,3$ and every prefix $S$,
\[
C_{P_i}(S)\le\max\Bigl(\abs{P_1},\ \frac{\abs{P_2}+\abs{P_3}}{2},\ \max(\abs{P_2},\abs{P_3})+c_0\Bigr) .
\]
\end{lemma}

\begin{proof}
Consider a prefix $S$ inside $P_2\cup P_3$, with $b$ elements of $P_2$ and $c$ elements of $P_3$.
During the alternation $b-c$ is $0$ or $1$.
When one of the two parts is exhausted, the difference of the counts moves towards the difference of the sizes and ends there.
So $\abs{b-c}\le c_0$ at every such prefix.
No element of $P_1$ has been read, hence
\[
C_{P_1}(S)=\min\bigl(b+c,\ \abs{P_2}+\abs{P_3}-b-c\bigr)\le\frac{\abs{P_2}+\abs{P_3}}{2} .
\]
The part $P_2$ has $b$ read elements and its complement has $c$ read elements, so
\[
C_{P_2}(S)\le\min(b,\abs{P_2}-b)+c\le(\abs{P_2}-b)+b+c_0=\abs{P_2}+c_0 ,
\]
and in the same way $C_{P_3}(S)\le(\abs{P_3}-c)+b\le\abs{P_3}+c_0$.

Consider now a prefix $S$ that contains $P_2\cup P_3$ and $a$ elements of $P_1$.
Then $C_{P_1}(S)=\min(a,\abs{P_1}-a)\le\abs{P_1}/2$.
The part $P_2$ is read completely, and its complement has $\abs{P_1}-a$ unread elements, so $C_{P_2}(S)\le\abs{P_1}-a\le\abs{P_1}$, and the same holds for $P_3$.
\end{proof}

\begin{lemma}\label{app:PH1:lem6}
Let $V$ have $d'$ elements, and let $\mathcal{A}$ be a finite family of subsets of $V$ with $s_0\le\abs{A}\le d'/2$ for every $A\in\mathcal{A}$, where $4s_0>d'$.
Suppose that the cuts $A\mid A^c$, $A\in\mathcal{A}$, are pairwise compatible.
Then any two members of $\mathcal{A}$ are disjoint or nested.
The family has at most three members that are maximal under inclusion, they are pairwise disjoint, and the members contained in one maximal member form a chain under inclusion.
\end{lemma}

\begin{proof}
Let $A,B\in\mathcal{A}$.
One of the sets $A\cap B$, $A\setminus B$, $B\setminus A$, $A^c\cap B^c$ is empty.
If $A^c\cap B^c$ is empty, then $A\cup B=V$ and $\abs{A\cap B}=\abs{A}+\abs{B}-d'\le0$, so $A\cap B$ is empty as well.
Hence $A$ and $B$ are disjoint or nested.
Two different maximal members are not nested, so they are disjoint.
Each has at least $s_0$ elements, and four disjoint sets of this size do not fit into $V$ because $4s_0>d'$.
Two members inside one maximal member $M$ cannot be disjoint, because $2s_0>d'/2\ge\abs{M}$.
So they are nested.
\end{proof}

\begin{proof}[Proof of \cref{app:PH1:thm2}, part (i)]
For each supplied cut choose a side with at most $d/2$ groups, and call it the smaller side of the cut.
Let $\mathcal{A}$ be the family of the smaller sides, without repetitions.
Its members have between $d/3$ and $d/2$ groups, so \cref{app:PH1:lem6} applies with $V=[d]$ and $s_0=d/3$.

Suppose that $\mathcal{A}$ has one or two maximal members, with the chains $\mathcal{A}_1$ and $\mathcal{A}_2$ below them, where $\mathcal{A}_2$ may be empty.
The members of $\mathcal{A}_1$ are subsets of the first maximal member and those of $\mathcal{A}_2$ are subsets of the second, and the two maximal members are disjoint.
Order the groups as follows: the smallest member of $\mathcal{A}_1$ first, then the successive differences of the chain $\mathcal{A}_1$ up to its largest member; at the end of the order the chain $\mathcal{A}_2$ in the reverse arrangement, with its smallest member last; and all other groups in between.
Every member of $\mathcal{A}_1$ is then the set of the first groups of the order, and every member of $\mathcal{A}_2$ is the set of the last groups.
By \cref{app:PH1:lem3} every supplied cut satisfies $C_A(S)\le(2d/3)/2=d/3$ at every prefix $S$.

Suppose that $\mathcal{A}$ has three maximal members.
They are disjoint and have at least $d/3$ groups each, so each has $d/3$ groups and they partition $[d]$.
A member of $\mathcal{A}$ inside a maximal member has at least $d/3$ groups and therefore equals it.
So $\mathcal{A}$ consists of the three parts $P_1,P_2,P_3$ of a partition into thirds.
In the order of \cref{app:PH1:lem5} we have $c_0=1$, and every supplied cut satisfies $C_A(S)\le d/3+1$ at every prefix.

In both cases the representation of \cref{app:PH1:lem1} along this order has width $W\le N\,m^{d/3+1}$.
By \cref{app:PH1:cor1}(i), with $\ell=d$, $v=m$ and $\omega=\log_27$, the test uses $O(d^2\,m\,W^{\log_27})$ operations, which is $\poly(d)\,N^{\log_27}\,m^{(\log_27)d/3+O(1)}$.
Reading the $2N$ tables, which have at most $m^{2d/3}$ entries each, and constructing the order are within this bound, because $2/3<(\log_27)/3$.
\end{proof}

For part (ii) we show that a family of pairwise $k$-compatible cuts falls into at most three clusters, each of which is close to a chain.

\begin{lemma}\label{app:PH1:lem7}
Let $\mathcal{A}$ be a finite family of subsets of $[d]$ with $d/3\le\abs{A}\le d/2$ for every $A\in\mathcal{A}$, and suppose that the cuts $A\mid A^c$, $A\in\mathcal{A}$, are pairwise $k$-compatible, where $24k<d$.
\begin{enumerate}[label=(\roman*)]
\item For all $A,B\in\mathcal{A}$,
\begin{equation}\label{eq:PH1:near-nested}
\min\bigl(\abs{A\cap B},\abs{A\setminus B},\abs{B\setminus A}\bigr)\le k .
\end{equation}
If $\abs{A\cap B}>k$ and $\abs{A}\le\abs{B}$, then $\abs{A\setminus B}\le k$.
\item In time polynomial in $\abs{\mathcal{A}}$ and $d$ the family can be divided into at most three classes, which we call clusters, with the following two properties.
If $B$ and $B'$ belong to the same cluster and $\abs{B}\le\abs{B'}$, then $\abs{B\setminus B'}\le k$.
If $B$ and $C$ belong to different clusters, then $\abs{B\cap C}\le k$.
\end{enumerate}
\end{lemma}

\begin{proof}
For (i), inclusion and exclusion give $\abs{A\cap B}=\abs{A}+\abs{B}-d+\abs{A^c\cap B^c}$, and $\abs{A}+\abs{B}\le d$.
So if $\abs{A^c\cap B^c}\le k$ then $\abs{A\cap B}\le k$, and $k$-compatibility implies \eqref{eq:PH1:near-nested}.
Let $\abs{A\cap B}>k$ and $\abs{A}\le\abs{B}$.
By \eqref{eq:PH1:near-nested}, $\abs{A\setminus B}\le k$ or $\abs{B\setminus A}\le k$, and in the second case $\abs{A\setminus B}=\abs{A}-\abs{A\cap B}\le\abs{B}-\abs{A\cap B}=\abs{B\setminus A}\le k$ as well.

For (ii) we form the clusters greedily.
As long as some set is not assigned, choose an unassigned set $A_i$ of the smallest cardinality, call it an anchor, and assign to its cluster every unassigned set $B$ with $\abs{A_i\cap B}>k$.
The anchor itself is assigned, since $\abs{A_i}\ge d/3>k$.
A member $B$ of the cluster of $A_i$ satisfies $\abs{A_i}\le\abs{B}$, hence $\abs{A_i\setminus B}\le k$ by (i).
A later anchor was not assigned to an earlier cluster, so two different anchors have at most $k$ common elements.
There are at most three anchors: the union of four anchors would have at least $4d/3-6k>d$ elements.

Let $B$ and $B'$ belong to the cluster of $A_i$, with $\abs{B}\le\abs{B'}$.
Both contain all but at most $k$ elements of $A_i$, so $\abs{B\cap B'}\ge d/3-2k>k$, and (i) gives $\abs{B\setminus B'}\le k$.

Let $B$ belong to the cluster of $A_i$ and $C$ to the cluster of a different anchor $A_j$, and suppose that $\abs{B\cap C}>k$.
By symmetry we may assume $\abs{B}\le\abs{C}$, so that $\abs{B\setminus C}\le k$ by (i).
Then $\abs{A_i\setminus C}\le\abs{A_i\setminus B}+\abs{B\setminus C}\le2k$ and $\abs{A_j\setminus C}\le k$.
Since $\abs{A_i\cap A_j}\le k$, this gives
\[
\abs{C}\ge\abs{A_i\cap C}+\abs{A_j\cap C}-\abs{A_i\cap A_j}\ge\Bigl(\frac d3-2k\Bigr)+\Bigl(\frac d3-k\Bigr)-k=\frac{2d}{3}-4k>\frac d2 ,
\]
which contradicts $\abs{C}\le d/2$.
\end{proof}

\begin{lemma}\label{app:PH1:lem8}
In the situation of \cref{app:PH1:lem7}, suppose that there are at most two clusters $\mathcal{A}_1$ and $\mathcal{A}_2$, and put
\begin{equation}\label{eq:PH1:error-e}
e=2\sqrt{kd}+5k+1 .
\end{equation}
In polynomial time one can find two chains $\mathcal{C}_1$ and $\mathcal{C}_2$ of subsets of $[d]$, such that every member of $\mathcal{C}_1$ is disjoint from every member of $\mathcal{C}_2$, such that every $B\in\mathcal{A}_i$ has a set $C\in\mathcal{C}_i$ with $\abs{B\triangle C}\le e$, and such that every member of $\mathcal{C}_i$ arises in this way.
\end{lemma}

\begin{proof}
Let $M_i$ be a member of $\mathcal{A}_i$ of the largest cardinality.
Put $D_1=M_1$ and $D_2=M_2\setminus M_1$.
Every $B\in\mathcal{A}_i$ has at most $2k$ elements outside $D_i$.
For $i=1$ this holds because $\abs{B\setminus M_1}\le k$ by \cref{app:PH1:lem7}(ii).
For $i=2$ we have $\abs{B\setminus M_2}\le k$ and $\abs{B\cap M_1}\le k$, again by \cref{app:PH1:lem7}(ii).

Put $\sigma=\max(1,\ceil{\sqrt{kd}})$ and divide the possible cardinalities into bins of $\sigma$ consecutive integers.
Fix a cluster $\mathcal{A}_i$.
In each bin that contains the cardinality of a member, choose one such member as the representative, and number the representatives $R_1,R_2,\dots$ by increasing bins.
Let $B$ be a member whose cardinality lies in the bin of $R_j$.
The cardinalities of $B$ and $R_j$ differ by less than $\sigma$, and the one with fewer elements has at most $k$ elements outside the other, so
\[
\abs{B\triangle R_j}\le\sigma+2k .
\]
Put $C_j^{*}=R_1\cup\dots\cup R_j$.
An earlier representative has fewer elements than $R_j$, so it has at most $k$ elements outside $R_j$.
The cardinalities lie between $d/3$ and $d/2$, so there are at most $d/\sigma+1$ bins, and $\abs{C_j^{*}\setminus R_j}\le(d/\sigma+1)\,k$.
Finally put
\[
C_j=C_j^{*}\cap D_i .
\]
The sets $C_j$ form a chain of subsets of $D_i$, and this chain is $\mathcal{C}_i$.
Since $D_1$ and $D_2$ are disjoint, members of $\mathcal{C}_1$ are disjoint from members of $\mathcal{C}_2$.
We have $C_j\setminus R_j\subseteq C_j^{*}\setminus R_j$ and $R_j\setminus C_j=R_j\setminus D_i$, because $R_j\subseteq C_j^{*}$.
Therefore, for a member $B$ in the bin of $R_j$,
\[
\abs{B\triangle C_j}\le\abs{B\triangle R_j}+\abs{R_j\triangle C_j}
\le\sigma+2k+\Bigl(\frac d\sigma+1\Bigr)k+2k .
\]
If $k\ge1$, then $\sigma\le\sqrt{kd}+1$ and $dk/\sigma\le\sqrt{kd}$, and the right side is at most $2\sqrt{kd}+5k+1=e$.
If $k=0$, then $\sigma=1$ and the right side is $1=e$.
All these sets are found by sorting the members and by set operations, in polynomial time.
\end{proof}

\begin{lemma}\label{app:PH1:lem9}
In the situation of \cref{app:PH1:lem7}, suppose that there are three clusters $\mathcal{A}_1,\mathcal{A}_2,\mathcal{A}_3$.
In polynomial time one can find a partition $P_1,P_2,P_3$ of $[d]$ whose parts have $\floor{d/3}$ or $\ceil{d/3}$ elements, such that every $B\in\mathcal{A}_i$ satisfies $\abs{B\triangle P_i}\le19k+2$.
\end{lemma}

\begin{proof}
Let $M_i$ be a member of $\mathcal{A}_i$ of the largest cardinality.
By \cref{app:PH1:lem7}(ii) the sets $M_1,M_2,M_3$ meet pairwise in at most $k$ elements.
So their cardinalities add up to at most $d+3k$, and since each is at least $d/3$, each is at most $d/3+3k$.
A member $B\in\mathcal{A}_i$ has at most $k$ elements outside $M_i$, and $\abs{M_i\setminus B}=\abs{M_i}-\abs{B}+\abs{B\setminus M_i}\le3k+k$.
Hence
\[
\abs{B\triangle M_i}\le5k .
\]
Put $D_1=M_1$, $D_2=M_2\setminus M_1$ and $D_3=M_3\setminus(M_1\cup M_2)$.
These sets are disjoint, and $\abs{M_i\setminus D_i}\le2k$.
The union of the $M_i$ has at least $d-3k$ elements, so at most $3k$ groups are uncovered.
Add them to $D_1$.
The result is a partition of $[d]$ whose parts have between $d/3-2k$ and $d/3+6k$ elements.
Choose target sizes in $\{\floor{d/3},\ceil{d/3}\}$ that add up to $d$, and move elements from parts above their target to parts below their target until all targets are met.
The number of moved elements is half of the sum of the three deviations from the targets, and each deviation is at most $6k+1$, so at most $9k+2$ elements are moved.
Let $P_1,P_2,P_3$ be the resulting partition.
The part $P_i$ differs from $M_i$ by the at most $2k$ elements of $M_i\setminus D_i$, the at most $3k$ uncovered elements and the at most $9k+2$ moved elements, so $\abs{P_i\triangle M_i}\le14k+2$.
Together with $\abs{B\triangle M_i}\le5k$ this gives the claim.
\end{proof}

\begin{proof}[Proof of \cref{app:PH1:thm2}, part (ii)]
Let $\mathcal{A}$ be the family of the smaller sides of the supplied cuts, as in part (i).
Since $k\le d/100000$, \cref{app:PH1:lem7} applies and gives at most three clusters.

Suppose that there are at most two clusters, and let $\mathcal{C}_1$ and $\mathcal{C}_2$ be the chains of \cref{app:PH1:lem8}.
Order the groups so that every member of $\mathcal{C}_1$ is the set of the first groups and every member of $\mathcal{C}_2$ is the set of the last groups, as in part (i).
Let $B\in\mathcal{A}_i$ and let $C\in\mathcal{C}_i$ satisfy $\abs{B\triangle C}\le e$.
The sides of the supplied cut $B\mid B^c$ have at most $2d/3$ groups, so both sides of the cut $C\mid C^c$ have at most $2d/3+e$ groups.
By \cref{app:PH1:lem3} we have $C_C(S)\le d/3+e/2$ at every prefix $S$, and by \cref{app:PH1:lem4}(i)
\begin{equation}\label{eq:PH1:two-chains}
C_B(S)\le\frac d3+\frac{3e}{2} .
\end{equation}

Suppose that there are three clusters, and let $P_1,P_2,P_3$ be the partition of \cref{app:PH1:lem9}.
Take the order of \cref{app:PH1:lem5}.
The sizes of $P_2$ and $P_3$ differ by at most one, so $c_0=1$, and all parts have at most $d/3+1$ elements.
So $C_{P_i}(S)\le d/3+2$ at every prefix, and by \cref{app:PH1:lem4}(i) every $B\in\mathcal{A}_i$ satisfies
\begin{equation}\label{eq:PH1:three-chains}
C_B(S)\le\frac d3+19k+4 .
\end{equation}

Since $k\le d/100000$ we have $\sqrt{kd}\le d/300$, hence $e\le d/150+d/20000+1$ by \eqref{eq:PH1:error-e}.
In both cases \eqref{eq:PH1:two-chains} and \eqref{eq:PH1:three-chains} give the uniform bound
\[
C_B(S)\le\frac{31d}{90}+4
\]
for every supplied cut and every prefix.
The width is therefore $W\le N\,m^{31d/90+4}$.
By \cref{app:PH1:cor1}(i) the test uses $O(d^2\,m\,W^{\log_27})$ operations.
Now $\log_27<17/6$, because $7^6=117649<131072=2^{17}$.
The exponent of $m$ is therefore at most
\[
1+\frac{17}{6}\Bigl(\frac{31d}{90}+4\Bigr)=\frac{527}{540}\,d+\frac{37}{3}<\frac{99d}{100}\qquad(d\ge1000).
\]
The clusters, the reference sets and the order are computed in time polynomial in the number of supplied cuts and in $d$, also when the number of distinct cuts is very large.
Reading the tables is within the bound.
\end{proof}

For part (iii) the exceptional groups must be found.

\begin{lemma}\label{app:PH1:lem10}
Given a list of cuts of $[d]$ and an integer $k\ge0$, one can deterministically find a set $E$ of at most $k$ groups such that the restrictions of the cuts to $[d]\setminus E$ are pairwise compatible, whenever such a set exists.
The search visits $O(4^k)$ configurations and spends time polynomial in the length of the list and in $d$ at each of them.
\end{lemma}

\begin{proof}
The search is a tree.
A node holds a set $E'$ of deleted groups, which is empty at the root.
At a node, look for two cuts of the list whose restrictions to $[d]\setminus E'$ are not compatible.
If there are none, stop and return $E'$.
Otherwise the four intersections of the sides of these two cuts inside $[d]\setminus E'$ are nonempty.
The node has up to four children, one for each of the four intersections whose addition to $E'$ keeps the size at most $k$, and the child deletes that intersection entirely.

Suppose that some set $E^{*}$ of at most $k$ groups makes all restrictions compatible, and that $E'\subseteq E^{*}$ at a node that does not stop.
The two cuts found at the node are compatible outside $E^{*}$, so $E^{*}$ contains one of their four intersections entirely.
The corresponding child exists and its set is again contained in $E^{*}$.
So by induction some branch stays inside $E^{*}$, and it ends at a node that stops.
Every child deletes at least one further group, so the depth is at most $k$ and the tree has $O(4^k)$ nodes.
\end{proof}

\begin{proof}[Proof of \cref{app:PH1:thm2}, parts (iii) and (iv)]
Let $E$ be the set found by \cref{app:PH1:lem10}, and put $k'=\abs{E}\le k$ and $V=[d]\setminus E$, a set of $d'=d-k'$ groups.
The two sides of a restricted cut have between $d/3-k'$ and $2d/3$ groups.
Let $\mathcal{A}$ be the family of the smaller sides of the restricted cuts.
Its members have between $s_0=d/3-k'$ and $d'/2$ elements, and $4s_0>d'$ because $k'\le d/1000$.
So \cref{app:PH1:lem6} applies.

If $\mathcal{A}$ has one or two maximal members, order $V$ as in part (i), so that every member of $\mathcal{A}$ consists of the first or of the last groups of $V$, and place the groups of $E$ at the end.
By \cref{app:PH1:lem3} a restricted cut has crossing exponent at most $(2d/3)/2=d/3$ at every prefix of $V$, and by \cref{app:PH1:lem4}(ii) the supplied cut has crossing exponent at most $d/3+k'$ at every prefix of $[d]$.

Suppose that $\mathcal{A}$ has three maximal members $M_1,M_2,M_3$.
They are disjoint subsets of $V$ with at least $d/3-k'$ elements each, so each has at most $d-k'-2(d/3-k')=d/3+k'$ elements, and at most $d-k'-3(d/3-k')=2k'$ groups of $V$ lie outside their union $V_0$.
A member of $\mathcal{A}$ inside $M_i$ has at least $d/3-k'$ elements, so it differs from $M_i$ in at most $2k'$ elements.
Order $V_0$ by \cref{app:PH1:lem5}, with $P_i=M_i$.
There $c_0\le2k'+1$, and the lemma gives, for the cuts $M_i\mid V_0\setminus M_i$ of $V_0$ and every prefix,
\[
C_{M_i}(S)\le\frac d3+k'+2k'+1=\frac d3+3k'+1 .
\]
A member $\bar A$ of $\mathcal{A}$ inside $M_i$ then has crossing exponent at most $d/3+5k'+1$ in $V_0$, by \cref{app:PH1:lem4}(i).
Now place the at most $2k'$ groups of $V\setminus V_0$ after $V_0$, and the $k'$ groups of $E$ at the end.
The supplied cut whose restriction to $V$ has the smaller side $\bar A$ restricts to the cut $\bar A\mid V_0\setminus\bar A$ of $V_0$.
By \cref{app:PH1:lem4}(ii), with at most $3k'$ added groups, its crossing exponent at every prefix of $[d]$ is at most
\[
\frac d3+8k'+1\le\frac d3+8k+1 .
\]
This bound also covers the case of one or two maximal members.

The test runs on the original factors on all $d$ groups, and the retained groups serve only to construct the order.
The width is $W\le N\,m^{d/3+8k+1}$, and \cref{app:PH1:cor1}(i) gives $O(d^2\,m\,W^{\log_27})$ operations, which together with the search of \cref{app:PH1:lem10} is the bound of (iii).
For $d\ge1000$ and $k\le d/1000$ we have $4^k\le m^{2k}\le m^{d/500}$ when $m\ge2$, and the exponent of $m$ in the second term is at most
\[
1+\frac{17}{6}\Bigl(\frac d3+\frac{8d}{1000}+1\Bigr)=\frac{23}{6}+\frac{2176}{2250}\,d<\frac{99d}{100} .
\]
When $m=1$ the tensor has one coefficient.
This proves (iii).

For (iv) we use the same orders.
The representation of \cref{app:PH1:lem1} is defined over $\Z$, and \cref{app:PH1:cor2}(i) with $\omega=\log_27$ replaces \cref{app:PH1:cor1}(i).
It finds a coefficient that is nonzero modulo $p$, or it constructs a coefficient circuit for $F/p$ whose variables belong to the $d$ original groups, within the same bounds.
The full order of the groups is used, and the construction does not stop at a prefix.
\end{proof}

\begin{remark}\label{app:PH1:rem2}
The hypotheses of \cref{app:PH1:thm2} allow linearly many distinct cuts in part (i), and in parts (ii) and (iii) the number of distinct cuts is not bounded by any polynomial in $d$.
They do not hold for all bipartitions whose sides have between $d/3$ and $2d/3$ groups.
Two cuts whose four intersections of sides have $d/4$ groups each are far from compatible, and the degree splitting of \cref{sec:src:5.3} produces such cuts.
The theorem therefore does not give a test for arbitrary families of balanced cuts.
\end{remark}

The orders above are not needed when the cuts lie close to a bounded number of reference cuts, even if these reference cuts cross each other.
Define the distance of two bipartitions of the $d$ groups by
\[
\operatorname{dist}(A\mid A^c,\,B\mid B^c)=\min\bigl(\abs{A\triangle B},\abs{A\triangle B^c}\bigr) .
\]
It is the Hamming distance of the indicator vectors of the sides, minimized over the choice of the side of one cut, and it does not depend on which side of the other cut is named, since $\abs{A^c\triangle B}=\abs{A\triangle B^c}$.
It satisfies the triangle inequality.
Indeed, for three cuts choose $B'\in\{B,B^c\}$ nearest to $A$ and then $C'\in\{C,C^c\}$ nearest to $B'$; then $\abs{A\triangle C'}\le\abs{A\triangle B'}+\abs{B'\triangle C'}$, and the two terms on the right are the distances of the first and second cut and of the second and third cut.
A ball of radius $r$ is the set of all cuts at distance at most $r$ from one cut, its centre.

\begin{corollary}\label{app:PH1:cor3}
Let $F$ be a sum of $N$ products over bipartitions of $d$ groups of alphabet $[m]$, with explicit tables over a field, and suppose that all sides have at most $h\le(1-\eta)d$ groups, for a constant $0<\eta<1$.
Suppose that the supplied bipartitions lie in the union of $K$ balls of radius $r$.
Let $E_K\ge1$ be an exponent such that the test of \cref{src:9.2} for at most $K$ bipartitions uses at most $m^{h}(N+2)^{E_K}$ operations; by that corollary one can take $E_K=2^{O(K)}$.
Then there is a deterministic zero test with witness that uses
\[
\poly(d)\,(N+2)^{E_K}\,m^{h+2E_Kr}
\]
operations.
The centres of the balls are not supplied.
For fixed $K$ and $r\le\eta d/(4E_K)$ the exponent of $m$ is at most $(1-\eta/2)d$ and the term exponent is a constant.
For integer tables and a prime $p$ the test also constructs the exact quotient by $p$, as in \cref{src:9.2}.
\end{corollary}

\begin{proof}
Go through the supplied cuts and call a cut an anchor if its distance from every earlier anchor is more than $2r$.
Two cuts in the same ball have distance at most $2r$ by the triangle inequality, so no ball contains two anchors, and there are at most $K$ anchors.
Every supplied cut is within distance $2r$ of an anchor.
The anchors are supplied cuts, so their sides have at most $h$ groups.

Consider one product $f[u_A]\,g[u_{A^c}]$ of the input, and let $B\mid B^c$ be an anchor at distance at most $2r$ from $A\mid A^c$, with the side $B$ named so that $D=A\triangle B$ has at most $2r$ elements.
For every tuple $w\in[m]^{D}$ form a product over the cut $B\mid B^c$ whose factors on $B$ and on $B^c$ are
\begin{align*}
f_w[u_B]&=f[u_{A\cap B},w_{A\setminus B}]\cdot\prod_{i\in B\setminus A}[u_i=w_i] ,\\
g_w[u_{B^c}]&=g[u_{A^c\cap B^c},w_{B\setminus A}]\cdot\prod_{i\in A\setminus B}[u_i=w_i] .
\end{align*}
Here $B$ is the disjoint union of $A\cap B$ and $B\setminus A$, and $B^c$ is the disjoint union of $A^c\cap B^c$ and $A\setminus B$.
For a tuple $u$ on all groups, only $w=u_D$ contributes to the sum over $w$, and its contribution is $f[u_A]\,g[u_{A^c}]$.
So
\[
f[u_A]\,g[u_{A^c}]=\sum_{w\in[m]^{D}}f_w[u_B]\,g_w[u_{B^c}] ,
\]
and this identity holds over the integers as well as over a field.

Replacing every product in this way gives an expression of $F$ as a sum of $N'\le N\,m^{2r}$ products over at most $K$ bipartitions, the anchors, with sides of at most $h$ groups.
Writing out the tables of the new factors takes $O(N\,d\,m^{h+2r})$ operations.
By \cref{src:9.2} the new expression is tested with
\[
\poly(d)\,m^{h}\,(N'+2)^{E_K}\le\poly(d)\,(N+2)^{E_K}\,m^{h+2E_Kr}
\]
operations, and this absorbs the cost of the replacement because $E_K\ge1$.
A witness for the new expression is a witness for $F$.
If $r\le\eta d/(4E_K)$, then $h+2E_Kr\le(1-\eta/2)d$.
For integer inputs the replacement is an identity over $\Z$, so the quotient that \cref{src:9.2} constructs for the new expression is the quotient of the original one.
\end{proof}

We turn to partitions with small blocks.
Here no order of the groups is good for all partitions.
Take the family of all perfect matchings of the $d$ groups: for every order of the groups some matching pairs each of the first $d/2$ groups with one of the last $d/2$ groups, and its crossing exponent at the middle prefix is $d/2$.
The width $m^{d/2}$ is too large for any available exponent.
The remedy is to split the label of a group into binary digits and to order the digits.
In the order used below, a few groups are read completely, and then the digits of all other groups are read in rounds, one digit of each group per round.
With a suitable size of the first batch, the crossing exponent of every partition with small blocks stays at most about $d/3$ or $2d/5$ at every prefix, in units of whole groups.

\begin{theorem}\label{app:PH1:thm3}
Let $F$ be a sum of $N$ partition products on $d$ groups of alphabet $[m]$, with explicit tables over a field $k$, and let $\omega$ be an available exponent over $k$.
Suppose that one of the following four conditions holds.
\begin{enumerate}[label=(\alph*)]
\item Every block has at most two groups, and $\omega=\log_27$.
\item Every block has at most three groups, and $\omega<5/2$.
\item Every block has one, two or four groups, and $\omega<5/2$.
\item Every block has one, three or five groups, and $\omega<5/2$.
\end{enumerate}
Then there are constants $\varepsilon>0$, $C$ and $d_0$, which depend only on $\omega$ and on the case, such that for all $d\ge d_0$ and all $m\ge1$ there is a deterministic zero test with witness that uses
\[
N^{C}\,\poly(d,\log(2m))\,m^{(1-\varepsilon)d}
\]
operations.
There is no restriction on the number of distinct partitions or on the way in which they cross.
\end{theorem}

Case (a) needs no hypothesis on the field, since Strassen's exponent is always available.
Cases (b), (c) and (d) assume an algorithm for matrix multiplication over $k$ of exponent below $5/2$, and Strassen's exponent $\log_27$ does not qualify.
The theorem covers, for instance, the family of all perfect matchings of the groups, with one or several products for each matching.
With $K$ partitions and $T$ products for each of them, $N=KT$ and the exponent of $T$ is the constant $C$.

The proof has two regimes, as the proofs of \cref{sec:src:10.1} have.
For large alphabets the labels are written in binary digits and the order of the digits described above is used.
Padding the alphabet to a power of two costs a factor $2^{O(d)}$, which a large alphabet absorbs.
For bounded alphabets this factor is too large.
There an order of the groups is used, which is good for all supplied partitions provided that their number is at most exponential in $d$ with a small rate.
It is found by the method of conditional expectations.
If there are more partitions than that, the number of terms is so large that listing all coefficients is within the bound.

We begin with the digit orders.
Let every group have $L\ge1$ binary digit coordinates.
At a prefix of an order of the $dL$ digit coordinates, let $a_i\in[0,1]$ be the fraction of the digits of group $i$ that have been read, and write $\mathbf{a}=(a_1,\dots,a_d)$.
A partition $\pi$ of the groups induces a partition of the digit coordinates, in which a block $B$ has $L\abs{B}$ coordinates and $L\sum_{i\in B}a_i$ of them have been read.
The crossing exponent of the induced partition at this prefix is therefore $L\,S_\pi(\mathbf{a})$, where
\[
S_\pi(\mathbf{a})=\sum_{B\in\pi}\min\Bigl(\sum_{i\in B}a_i,\ \abs{B}-\sum_{i\in B}a_i\Bigr) .
\]
For a number $f\le d$ of groups, the digit order with a first batch of $f$ groups is the following order.
Fix a set $T$ of $f$ groups, of arbitrary choice.
Read all digits of the groups of $T$, one group after the other.
Then read the digits of the other groups in $L$ rounds, where round $j$ reads the $j$-th digit of every group outside $T$, in a fixed order of these groups.

\begin{lemma}\label{app:PH1:lem11}
Let $\pi$ be a partition of the $d$ groups and let $\mathbf{a}$ be the vector of read fractions at any prefix of the digit order with a first batch of $f$ groups.
\begin{enumerate}[label=(\alph*)]
\item If every block of $\pi$ has at most two groups and $f=\floor{d/3}$, then $S_\pi(\mathbf{a})\le d/3+1+d/L$.
\item If every block of $\pi$ has at most three groups and $f=\floor{d/5}$, then $S_\pi(\mathbf{a})\le2d/5+1+d/L$.
\item If every block of $\pi$ has one, two or four groups and $f=\floor{2d/5}$, then $S_\pi(\mathbf{a})\le2d/5+1+d/L$.
\end{enumerate}
\end{lemma}

\begin{proof}
Each summand of $S_\pi(\mathbf{a})$ is at most the read amount $\sum_{i\in B}a_i$ of its block and at most the unread amount $\sum_{i\in B}(1-a_i)$.
So
\begin{equation}\label{eq:PH1:read-unread}
S_\pi(\mathbf{a})\le\sum_ia_i\qquad\text{and}\qquad S_\pi(\mathbf{a})\le\sum_i(1-a_i) .
\end{equation}
Each summand changes by at most $\sum_{i\in B}\abs{a_i-a'_i}$ when $\mathbf{a}$ is replaced by $\mathbf{a}'$, and the blocks partition the groups, so
\begin{equation}\label{eq:PH1:S-lipschitz}
\abs{S_\pi(\mathbf{a})-S_\pi(\mathbf{a}')}\le\sum_i\abs{a_i-a'_i} .
\end{equation}

At a prefix inside the first batch only groups of $T$ have positive fractions, and \eqref{eq:PH1:read-unread} gives $S_\pi(\mathbf{a})\le f$.
In all three cases $f\le2d/5$, and in case (a) $f\le d/3$.

For $0\le b\le1$ let $\mathbf{a}^{(b)}$ be the vector with the entries $1$ on $T$ and $b$ outside $T$.
A prefix inside round $j$ has the fraction $j/L$ on the groups that the round has visited and $(j-1)/L$ on the other groups outside $T$.
It differs from $\mathbf{a}^{(b)}$ with $b=(j-1)/L$ by at most $1/L$ in each coordinate, so by \eqref{eq:PH1:S-lipschitz}
\[
S_\pi(\mathbf{a})\le S_\pi(\mathbf{a}^{(b)})+d/L .
\]
It remains to bound $S_\pi(\mathbf{a}^{(b)})$ for $0\le b\le1$ in the three cases.

Case (a).
Let $b\ge1/2$.
By \eqref{eq:PH1:read-unread}, $S_\pi(\mathbf{a}^{(b)})\le(d-f)(1-b)\le(d-f)/2\le d/3+1$.
Let $b\le1/2$.
A block inside $T$ contributes zero.
A single group outside $T$ contributes $\min(b,1-b)=b$, and a pair of two groups outside $T$ contributes $\min(2b,2-2b)=2b$.
A mixed pair, with one group in $T$ and one outside, contributes $\min(1+b,1-b)=1-b$.
Let $q$ be the number of mixed pairs; then $q\le f$.
The $d-f-q$ groups outside $T$ that are not in mixed pairs contribute $b$ each, so
\[
S_\pi(\mathbf{a}^{(b)})=(d-f-q)\,b+q\,(1-b)=(d-f)\,b+q\,(1-2b)\le(d-f)\,b+f\,(1-2b)=f+(d-3f)\,b .
\]
Since $0\le d-3f\le2$ and $b\le1/2$, this is at most $f+1\le d/3+1$.

Case (b).
If $b\le1/4$, then by \eqref{eq:PH1:read-unread}
\[
S_\pi(\mathbf{a}^{(b)})\le f+(d-f)\,b\le f+\frac{d-f}{4}=\frac d4+\frac{3f}{4}\le\frac{2d}{5} .
\]
If $b\ge1/2$, then $S_\pi(\mathbf{a}^{(b)})\le(d-f)(1-b)\le(d-f)/2\le2d/5+1$, because $f\ge(d-4)/5$.
Let $1/4\le b\le1/2$.
A block $B$ that contains $t\ge1$ groups of $T$ has the read amount $t+(\abs{B}-t)\,b\ge1+(\abs{B}-1)\,b$, and
\[
1+(\abs{B}-1)\,b-\frac{\abs{B}}{2}\ge1+\frac{\abs{B}-1}{4}-\frac{\abs{B}}{2}=\frac{3-\abs{B}}{4}\ge0 .
\]
So at least half of such a block is read, and it contributes its unread amount, which is $1-b$ for each of its groups outside $T$.
Let $q$ be the number of groups outside $T$ that lie in blocks meeting $T$.
Each such block has at most two groups outside $T$, and there are at most $f$ such blocks, so $q\le2f$.
A block that does not meet $T$ contributes $\min(\abs{B}b,\abs{B}(1-b))=\abs{B}\,b$.
Hence
\[
S_\pi(\mathbf{a}^{(b)})=(d-f-q)\,b+q\,(1-b)=(d-f)\,b+q\,(1-2b)\le2f+(d-5f)\,b\le\frac{d-f}{2}\le\frac{2d}{5}+1 .
\]

Case (c).
If $b\ge1/3$, then $S_\pi(\mathbf{a}^{(b)})\le(d-f)(1-b)\le\tfrac23(d-f)\le2d/5+1$, because $f\ge(2d-4)/5$.
Let $b\le1/3$.
For a block $B$ let $q_B=\abs{B\cap T}/\abs{B}$ be the fraction of its groups in the first batch.
Its read amount is $\abs{B}\,(b+(1-b)q_B)$ and its unread amount is $\abs{B}\,(1-b)(1-q_B)$, so
\[
S_\pi(\mathbf{a}^{(b)})=\sum_{B\in\pi}\abs{B}\,\phi_b(q_B),\qquad\phi_b(q)=\min\bigl(b+(1-b)\,q,\ (1-b)(1-q)\bigr) .
\]
The function $\phi_b$ is concave on $[0,1]$, as a minimum of two affine functions, and its slopes have absolute value $1-b\le1$.
Let $\widehat{\phi}_b$ be the function that agrees with $\phi_b$ at the points $0,1/4,1/2,3/4,1$ and is linear between consecutive points.
It is concave as well, and its slopes have absolute value at most one.
The blocks have one, two or four groups, so every $q_B$ is one of these five points and $\phi_b(q_B)=\widehat{\phi}_b(q_B)$.
The weights $\abs{B}/d$ add up to one, and $\sum_B(\abs{B}/d)\,q_B=\abs{T}/d=f/d$.
By concavity,
\[
\frac{S_\pi(\mathbf{a}^{(b)})}{d}=\sum_{B\in\pi}\frac{\abs{B}}{d}\,\widehat{\phi}_b(q_B)\le\widehat{\phi}_b\bigl(f/d\bigr) .
\]
For $b\le1/3$ the first affine function is the smaller one at $q=1/4$ and the second is the smaller one at $q=1/2$, so
\[
\phi_b(1/4)=\frac14+\frac{3b}{4},\qquad\phi_b(1/2)=\frac{1-b}{2} .
\]
The point $2/5$ is the combination of $1/4$ and $1/2$ with the weights $2/5$ and $3/5$, hence
\[
\widehat{\phi}_b(2/5)=\frac25\Bigl(\frac14+\frac{3b}{4}\Bigr)+\frac35\cdot\frac{1-b}{2}=\frac25
\]
for every $b\le1/3$.
Since $\abs{f/d-2/5}\le1/d$ and the slopes are at most one in absolute value, $\widehat{\phi}_b(f/d)\le2/5+1/d$, and $S_\pi(\mathbf{a}^{(b)})\le2d/5+1$.
\end{proof}

For bounded alphabets we need an order of the groups themselves.
The next lemma bounds the expected crossing exponent at a random prefix, and the one after it turns this into one order for all supplied partitions.

\begin{lemma}\label{app:PH1:lem12}
Let $\pi$ be a partition of the $d$ groups, let $0\le n_0\le d$, and let $S$ be a uniformly random set of $n_0$ groups.
\begin{enumerate}[label=(\roman*)]
\item If every block of $\pi$ has at most three groups, then $\mathbb{E}\,C_\pi(S)\le d/4+1$.
\item If every block of $\pi$ has one, two or four groups and $d\ge12$, then $\mathbb{E}\,C_\pi(S)\le5d/16+8$.
\end{enumerate}
\end{lemma}

\begin{proof}
For (i), a block with one group contributes zero.
A pair contributes one when $S$ separates its two groups, which has probability $2n_0(d-n_0)/(d(d-1))$.
A triple contributes one when $S$ contains one or two of its groups.
In that case exactly two of its three pairs are separated, so its contribution is half the number of its separated pairs, and its expected contribution is $3n_0(d-n_0)/(d(d-1))$.
If there are $n_2$ pairs and $n_3$ triples, then $2n_2+3n_3\le d$ and
\[
\mathbb{E}\,C_\pi(S)=(2n_2+3n_3)\,\frac{n_0(d-n_0)}{d(d-1)}\le\frac{d^2}{4(d-1)}\le\frac d4+1 .
\]

For (ii), let $S$ be the set of the groups at the first $n_0$ positions of a uniformly random order of the groups.
Let $B$ be a block with $j\in\{2,4\}$ groups, and let $J$ be the number of its groups in $S$.
The positions of the groups of $B$ are $j$ distinct positions, uniformly distributed among all tuples of $j$ distinct positions.
Compare them with $j$ independent uniformly random positions.
These are distinct with probability at least $1-\binom j2/d$, and given that they are distinct they have the distribution just described.
Let $J'$ be the number of the independent positions that are at most $n_0$.
It is binomial with parameters $j$ and $x=n_0/d$.
With $g(i)=\min(i,j-i)$ we get
\[
\mathbb{E}\,g(J)=\mathbb{E}\bigl[g(J')\bigm|\text{distinct}\bigr]\le\frac{\mathbb{E}\,g(J')}{1-\binom j2/d} .
\]
Put $y=x(1-x)\le1/4$.
For $j=2$ we have $\mathbb{E}\,g(J')=2x(1-x)=2y\le1/2$.
For $j=4$ the values $g=1,2,1$ at $i=1,2,3$ give
\[
\mathbb{E}\,g(J')=4x(1-x)^3+12x^2(1-x)^2+4x^3(1-x)=4y(1-2y)+12y^2=4y(1+y)\le\frac54 .
\]
For $d\ge12$ we have $1/(1-1/d)\le1+2/d$ and $1/(1-6/d)\le1+12/d$.
So $\mathbb{E}\,g(J)\le1/2+1/d$ for a pair and $\mathbb{E}\,g(J)\le5/4+15/d$ for a block of four, and in both cases $\mathbb{E}\,g(J)\le\tfrac{5}{16}\,j+15/d$.
There are at most $d/2$ blocks with more than one group, and summing over them gives $\mathbb{E}\,C_\pi(S)\le5d/16+15/2$.
\end{proof}

\begin{lemma}\label{app:PH1:lem13}
Let $\rho_0<\rho$ and $c_1\ge0$ be constants, and put $c=(\rho-\rho_0)^2/64$.
There is a number $d_1$, depending only on these constants, with the following property.
Let $d\ge d_1$, and let $\pi_1,\dots,\pi_K$ be partitions of the $d$ groups with $K\le e^{cd}$ such that
\[
\mathbb{E}\,C_{\pi_a}(S)\le\rho_0d+c_1
\]
for every $a$, every $0\le n_0\le d$ and a uniformly random set $S$ of $n_0$ groups.
Then there is an order of the groups such that $C_{\pi_a}(S)\le\rho d$ for every $a$ and every prefix $S$ of the order.
It can be found deterministically in time polynomial in $K$ and $d$.
\end{lemma}

\begin{proof}
Existence.
Take a uniformly random order of the groups and let $S_{n_0}$ be the set of its first $n_0$ groups, which is a uniformly random set of that size.
Fix a partition $\pi$ of the list and a number $n_0$, and let $Z_j$ be the conditional expectation of $C_\pi(S_{n_0})$ given the first $j$ groups of the order.
Then $Z_0=\mathbb{E}\,C_\pi(S_{n_0})$ and $Z_d=C_\pi(S_{n_0})$.
We claim that $\abs{Z_{j+1}-Z_j}\le2$.
Fix the first $j$ groups and let $g$ and $g'$ be two groups that can come next.
Exchanging $g$ and $g'$ everywhere is a bijection between the orders that continue with $g$ and those that continue with $g'$.
It changes the set $S_{n_0}$ by at most the exchange of one of its elements for an element outside.
Removing or adding one element changes one of the minima in $C_\pi$ by at most one, so the exchange changes $C_\pi(S_{n_0})$ by at most two.
Hence the conditional expectations given that the next group is $g$ and given that it is $g'$ differ by at most two.
The number $Z_j$ is the average of these conditional expectations over the next group, so $\abs{Z_{j+1}-Z_j}\le2$.

A random variable $X$ of mean zero with $\abs{X}\le2$ satisfies $\mathbb{E}\,e^{\lambda X}\le\cosh(2\lambda)\le e^{2\lambda^2}$ for every real $\lambda$, because $e^{\lambda x}\le\frac{2-x}{4}e^{-2\lambda}+\frac{2+x}{4}e^{2\lambda}$ for $\abs{x}\le2$ by convexity.
Applying this to the $d$ increments, conditionally on the past, gives $\mathbb{E}\,e^{\lambda(Z_d-Z_0)}\le e^{2\lambda^2d}$.
By Markov's inequality with $\lambda=t/(4d)$,
\[
\Pr\bigl[C_\pi(S_{n_0})>\mathbb{E}\,C_\pi(S_{n_0})+t\bigr]\le e^{-t^2/(8d)}\qquad(t>0).
\]
Take $t=(\rho-\rho_0)d-c_1$, which is at least $(\rho-\rho_0)d/2$ when $d\ge2c_1/(\rho-\rho_0)$.
Then the probability that $C_\pi(S_{n_0})>\rho d$ is at most $e^{-(\rho-\rho_0)^2d/32}=e^{-2cd}$.
We call a pair of a partition of the list and a number $n_0$ with $C_\pi(S_{n_0})>\rho d$ a violation.
The expected number of violations is at most $K(d+1)e^{-2cd}\le(d+1)e^{-cd}$, and this is less than one for $d\ge d_1$.
So an order without violations exists.

Construction.
We choose the groups of the order one after the other and keep the conditional expectation of the number of violations below one.
Suppose that the first $j$ groups are chosen, and let $S_0$ be the set of these groups.
For $n_0\le j$ the set $S_{n_0}$ is determined.
For $n_0>j$ it consists of $S_0$ and of a uniformly random set of $n_0-j$ of the other groups.
For a block $B$ with $s=\abs{B}$ and $r=\abs{B\cap S_0}$ form the polynomial
\[
g_B(x,y)=\sum_{i=0}^{s-r}\binom{s-r}{i}\,x^{i}\,y^{\min(r+i,\,s-r-i)} .
\]
The coefficient of $x^{n_0-j}y^{c'}$ in the product $\prod_{B\in\pi}g_B$ is the number of sets of $n_0-j$ further groups for which $C_\pi(S_{n_0})=c'$.
Dividing by $\binom{d-j}{n_0-j}$ gives the conditional probability of this value.
The product has degree at most $d$ in each variable and coefficients of $O(d)$ bits, and it is computed with polynomially many operations.
Summing the conditional probabilities of the values above $\rho d$ over all partitions of the list and all $n_0$ gives the conditional expected number of violations.
For the next position we choose the group for which this number is smallest.
The current number is the average of the numbers for the possible next groups, so it does not increase.
At the start it is less than one.
At the end it is the number of violations of the order that was constructed, an integer less than one, so there is no violation.
\end{proof}

\begin{proof}[Proof of \cref{app:PH1:thm3}]
If $m=1$ the tensor has one coefficient, which is computed with $O(Nd)$ operations.
Let $m\ge2$, and let $K\le N$ be the number of distinct supplied partitions.

Case (d).
Take any order of the groups.
A block with $j\in\{1,3,5\}$ groups contributes at most $\floor{j/2}\le2j/5$ to the crossing exponent at any set $S$, so $C_\pi(S)\le2d/5$ for every supplied partition and every prefix.
The width is $W\le N\,m^{2d/5}$, and \cref{app:PH1:cor1}(i) gives $O(d^2\,m\,W^{\omega})=O(d^2N^{\omega}m^{2\omega d/5+1})$ operations.
Put $\eta_0=1-2\omega/5>0$.
For $d\ge2/\eta_0$ the exponent of $m$ is at most $(1-\eta_0/2)d$.
This proves case (d), for every alphabet.

Cases (a), (b), (c): large alphabets.
Put $\beta=1/3$ in case (a) and $\beta=2/5$ in cases (b) and (c), and $\eta_0=1-\omega\beta$.
Then $\eta_0>0$, because $\log_27<3$ and $\omega<5/2$, respectively.
Let $m_0=\ceil{2^{4\omega(1+\beta)/\eta_0}}$, and let $m\ge m_0$.
Put $L=\ceil{\log_2m}$ and $Q=2^L$, so that $m\le Q<2m$.
Write every label by $L$ binary digits, and extend every factor table by zeros at the tuples in which some group has a label outside $[m]$.
The padded tensor on the $dL$ digit coordinates vanishes at every tuple with an invalid label and agrees with $F$ elsewhere.
So it is zero if and only if $F$ is zero, and a nonzero coefficient of it is a nonzero coefficient of $F$.
The padded tensor is a sum of $N$ partition products along the induced partitions of the digit coordinates.
Take the digit order with a first batch of $f$ groups, with $f$ as in \cref{app:PH1:lem11}.
By that lemma the crossing exponent of every induced partition at every prefix is at most $L(\beta d+1+d/L)$, so the width of the representation of \cref{app:PH1:lem1} with $v=2$ is
\[
W\le N\,2^{d}\,Q^{\beta d+1} .
\]
By \cref{app:PH1:cor1}(i), with $\ell=dL$ and $v=2$, the test uses $O(d^2L^2\,W^{\omega})$ operations, and
\[
W^{\omega}\le N^{\omega}\,2^{\omega d}\,(2m)^{\omega(\beta d+1)}=N^{\omega}\,2^{\omega(1+\beta)d+\omega}\,m^{\omega\beta d+\omega} .
\]
Since $m\ge m_0$, we have $2^{\omega(1+\beta)d}\le m^{\eta_0d/4}$, and for $d\ge4\omega/\eta_0$ also $m^{\omega}\le m^{\eta_0d/4}$.
The number of operations is therefore $N^{\omega}\,\poly(d,\log(2m))\,m^{(1-\eta_0/2)d}$.
The padded tables have at most $Q^{4}$ entries each, and writing them down is within this bound.

Cases (a), (b), (c): bounded alphabets.
Let $2\le m<m_0$.
Put $(\rho_0,\rho)=(1/4,3/10)$ in cases (a) and (b) and $(\rho_0,\rho)=(5/16,21/64)$ in case (c), and let $c=(\rho-\rho_0)^2/64$.
In all cases $3\rho<1$.
Suppose first that $K\le e^{cd}$.
By \cref{app:PH1:lem12} the hypothesis of \cref{app:PH1:lem13} holds, and for $d\ge d_1$ we obtain an order of the groups with $C_\pi(S)\le\rho d$ for every supplied partition and every prefix.
The width is $W\le N\,m^{\rho d}$.
By \cref{app:PH1:cor1}(i) with Strassen's exponent, which is less than $3$, the test uses $O(d^2\,m\,W^{3})=O(d^2N^{3}m^{3\rho d+1})$ operations.
For $d\ge2/(1-3\rho)$ the exponent of $m$ is at most $(1-(1-3\rho)/2)\,d$.
The order is found in time polynomial in $K\le N$ and $d$.

Suppose now that $K>e^{cd}$.
We compute all $m^{d}$ coefficients of $F$ from the tables, with $O(Nd\,m^{d})$ operations.
For every $\varepsilon>0$,
\[
m^{\varepsilon d}\le m_0^{\varepsilon d}=e^{\varepsilon d\ln m_0}<K^{\varepsilon\ln(m_0)/c}\le N^{\varepsilon\ln(m_0)/c} ,
\]
so this cost is at most $N^{1+\varepsilon\ln(m_0)/c}\,d\,m^{(1-\varepsilon)d}$.

Take $\varepsilon=\min(\eta_0/2,(1-3\rho)/2)$ and $C=\max(3,1+\varepsilon\ln(m_0)/c)$, and let $d_0$ exceed the finitely many lower bounds on $d$ that were used.
All branches then satisfy the bound of the theorem.
In every branch the test returns a witness: \cref{app:PH1:cor1} returns one for the coordinates of its order, a nonzero coefficient of the padded tensor has valid labels, and the dense computation finds a nonzero coefficient directly.
\end{proof}

\begin{remark}\label{app:PH1:rem3}
For integer tables and a prime $p$, \cref{app:PH1:cor2}(i) applies along the same orders, provided that the exponent $\omega$ that is used is also available over $\Z$.
In case (d), and in the branch for bounded alphabets with an order of the groups, it constructs a coefficient circuit for $F/p$ on the original groups.
In the branch with binary digits it constructs a circuit for the quotient of the padded tensor, whose variables belong to the $dL$ digit coordinates.
This is not a coefficient circuit on the original groups.
A variable of an original group and a label corresponds to a product of $L$ digit variables, and to combine the digit variables of one group into one variable is a regrouping of a tensor on that group.
It is not a substitution of variables in a circuit.
No efficient regrouping is asserted here.
The results for orders of the original groups, in particular \cref{app:PH1:thm2}(iv), do not have this limitation.
\end{remark}

The orders constructed so far keep the width small at every prefix.
The test of \cref{app:PH1:cor1}(ii) needs less: a small width up to one position $i_0$, and few pivots at that position, since the remaining coordinates are then enumerated.
At position $i_0$ the width of a term is $v^{C_\pi(S)}$, where $S$ is the set of the groups read so far.
A block of which a strict majority has been read contributes to $C_\pi(S)$ at least one less than its number of read groups.
So if the first groups of the order are chosen at random, each with a fixed probability $q$, and the partitions have many blocks of size at most $h$, then many blocks are read by a strict majority, and the number of pivots is smaller than the number of prefix tuples by a factor $m$ for each such block.
The next theorem makes this deterministic.
Its partitions may also contain blocks of any size, and the number of distinct partitions may be exponential in $\mu$, a quantity defined below.

For an integer $j\ge1$ and $0<q<1$ let $\mathrm{Bin}(j,q)$ denote a binomial random variable with $j$ trials and success probability $q$.

\begin{theorem}\label{app:PH1:thm4}
Let $k$ be a field and $\omega$ an available exponent over $k$, and fix rational constants $0<q<\alpha<1/\omega$.
For an integer $h\ge1$ put
\[
b_h=\min_{1\le j\le h}\Pr\bigl[\mathrm{Bin}(j,q)>j/2\bigr] .
\]
Let $F$ be a sum of $N$ partition products on $d$ groups of alphabet $[m]$, with explicit tables over $k$.
Let $K$ be the number of distinct partitions of the input and $H$ the largest size of a block.
Suppose that every partition of the input has at least $r_0$ blocks of size at most $h$, and that its other blocks have arbitrary sizes.
Put $\mu=r_0b_h$ and $t=\floor{\mu/2}$, and suppose that
\begin{equation}\label{eq:PH1:majority-condition}
e^{-2(\alpha-q)^2d}+K\,e^{-\mu/8}<1 .
\end{equation}
Then there is a deterministic zero test with witness over $k$ that uses
\[
\poly(N,d)\,\bigl(m^{H}+m^{\omega\alpha d+1}+m^{d-t}\bigr)
\]
operations.
For integer tables, whose entries may be scalar DAGs, and a prime $p$, the same bound in field operations and operations on scalar DAGs suffices to find a coefficient that is nonzero modulo $p$ or to construct a coefficient circuit for $F/p$ on the $d$ original groups, provided that $\omega$ is also available over $\Z$.
No bound on the expanded heights is needed.
The sizes of the blocks may differ, and the partitions may cross in arbitrary ways.
Condition \eqref{eq:PH1:majority-condition} can be replaced by an exact check that the number $\Phi_0$ defined in the proof is less than one.
\end{theorem}

\begin{proof}
Step 1: a random prefix set.
Put every group into a set $P$ independently with probability $q$.

The size of $P$ is a sum of $d$ independent variables with values in $\{0,1\}$ and mean $q$.
For one such variable $Y$ the argument in the proof of \cref{src:10.1:lem1} shows that $\mathbb{E}\,e^{\lambda(Y-q)}\le e^{\lambda^2/8}$ for every real $\lambda$, because the function $\psi(\lambda)=\log(1-q+qe^{\lambda})-\lambda q$ satisfies $\psi(0)=\psi'(0)=0$ and $\psi''\le1/4$ everywhere, the second derivative being the variance of a variable with values in $\{0,1\}$.
Multiplying over the $d$ groups and applying Markov's inequality to $e^{\lambda(\abs{P}-qd)}$ with $\lambda=4(\alpha-q)$ gives
\[
\Pr\bigl[\abs{P}>\alpha d\bigr]\le e^{d\lambda^2/8-\lambda(\alpha-q)d}=e^{-2(\alpha-q)^2d} .
\]

Fix a partition $\pi$ of the input.
We say that a block $B$ of $\pi$ is read by a strict majority if $\abs{B\cap P}>\abs{B}/2$.
Let $X_\pi$ be the number of blocks of $\pi$ of size at most $h$ that are read by a strict majority.
For a block of size $j\le h$ the number $\abs{B\cap P}$ is binomial with $j$ trials, so the block is read by a strict majority with probability at least $b_h$.
The blocks are disjoint, so these events are independent, and $\mathbb{E}X_\pi\ge r_0b_h=\mu$.
For a sum $X$ of independent variables with values in $\{0,1\}$ and means $p_i$, and for $\lambda>0$,
\[
\mathbb{E}\,e^{-\lambda X}=\prod_i\bigl(1+p_i(e^{-\lambda}-1)\bigr)\le\exp\bigl((e^{-\lambda}-1)\,\mathbb{E}X\bigr) .
\]
With $\lambda=\ln2$ and Markov's inequality applied to $e^{-\lambda X_\pi}$ this gives
\[
\Pr\bigl[X_\pi<\mu/2\bigr]\le e^{\lambda\mu/2}\,e^{-\mathbb{E}X_\pi/2}\le e^{(\ln2-1)\mu/2}\le e^{-\mu/8} ,
\]
since $(1-\ln2)/2>1/8$.
The event $X_\pi<t$ is contained in the event $X_\pi<\mu/2$.

We call the event $\abs{P}>\alpha d$, and the event $X_\pi<t$ for each of the $K$ distinct partitions, the failures.
By \eqref{eq:PH1:majority-condition} the expected number of failures is less than one.

Step 2: derandomization.
We fix the membership of the groups $1,\dots,d$ in $P$ one after the other.
Suppose that the membership of the first $j$ groups is fixed.
The conditional probability of each failure is then computed exactly.
For the size, if $f$ of the fixed groups are in $P$, it is the probability that $f$ plus a binomial variable with $d-j$ trials exceeds $\alpha d$, a finite sum of terms $\binom{d-j}{i}q^{i}(1-q)^{d-j-i}$.
For a partition $\pi$ and a block $B$ of size at most $h$, with $f_B$ fixed groups in $P$ and $u_B$ groups not yet fixed, the conditional probability $p_B$ that $B$ is read by a strict majority is the probability that $f_B$ plus a binomial variable with $u_B$ trials exceeds $\abs{B}/2$.
The blocks remain conditionally independent, so the coefficient of $x^{c}$ in $\prod_B(1-p_B+p_Bx)$ is the conditional probability that $X_\pi=c$, and the conditional probability of $X_\pi<t$ is the sum of the coefficients with $c<t$.
Let $\Phi_j$ be the sum of the conditional probabilities of all failures, and let $\Phi_0$ be its value before any membership is fixed.
The next group is put into $P$ or left out, whichever gives the smaller value of $\Phi_{j+1}$.
Since $\Phi_j$ is the average of the two values with the weights $q$ and $1-q$, we get $\Phi_{j+1}\le\Phi_j$.
By Step~1, $\Phi_0<1$, and this inequality can also be checked directly.
At the end $\Phi_d$ is the number of failures of the set $P$ that was constructed, an integer less than one.
So $\abs{P}\le\alpha d$, and every partition of the input has at least $t$ blocks of size at most $h$ that are read by a strict majority.
Since $q$ is a fixed rational number, all these probabilities are rational numbers with numerators and denominators of bit length polynomial in $d$, also when $h$ grows with $d$.
The construction takes time polynomial in $K$ and $d$.

Step 3: the test.
Order the groups so that those of $P$ come first, in any order, and let $i_0=\abs{P}$.
At a prefix $S\subseteq P$ every term has $C_\pi(S)\le\abs{S}\le\alpha d$, so the widths of \cref{app:PH1:lem1} satisfy $W_{\le i_0}\le N\,m^{\alpha d}$.
At the prefix $P$ a block $B$ that is read by a strict majority satisfies $\min(\abs{B\cap P},\abs{B\setminus P})\le\abs{B\cap P}-1$, so
\[
C_\pi(P)\le\sum_{B\in\pi}\abs{B\cap P}-X_\pi\le\abs{P}-t
\]
for every partition of the input, and $W_{i_0}\le N\,m^{\abs{P}-t}$.
\Cref{app:PH1:cor1}(ii), with $\ell=d$ and $v=m$, gives a zero test with witness using
\[
O\bigl(d^2\,m\,(N\,m^{\alpha d})^{\omega}+N\,d\,N\,m^{\abs{P}-t}\,m^{d-\abs{P}}\bigr)=O\bigl(N^{\omega}d^2\,m^{\omega\alpha d+1}+N^2d\,m^{d-t}\bigr)
\]
operations.
Reading the tables costs $O(N\,d\,m^{H})$ operations.
Only the label states of \cref{app:PH1:lem1} are used, and no table is factorized.
For integer inputs \cref{app:PH1:cor2}(ii) gives the same bound, with the additional term $O(N\,d^2\,m^{H})$, and the circuit it constructs is a coefficient circuit on the $d$ original groups.
\end{proof}

The next corollary makes \cref{app:PH1:thm4} quantitative.
Part (ii) allows blocks whose size grows logarithmically with $d$, at the price of a saving in the exponent of $m$ that is smaller than a constant fraction of $d$.
Part (iii) gives a saving by a constant fraction of $d$ when every partition has a constant fraction of small blocks.

\begin{corollary}\label{app:PH1:cor4}
In the setting of \cref{app:PH1:thm4} put $\beta=2\sqrt{q(1-q)}$ and $c_q=q/(2(1-q))$.
\begin{enumerate}[label=(\roman*)]
\item For every $h\ge1$,
\[
b_h\ge\frac{c_q\,\beta^{h}}{h+1} ,
\]
and $\beta<1$.
\item Suppose that all blocks of the input have at most $h$ groups, and take $r_0=\ceil{d/h}$.
Then $\mu\ge c_q\,d\,\beta^{h}/(h(h+1))$.
If $h\le a\ln d$ for a fixed $a<1/(-\ln\beta)$, this is at least $d^{\,1-a(-\ln\beta)}/\polylog(d)$.
If moreover $\ln K\le\mu/16$, then for all sufficiently large $d$ condition \eqref{eq:PH1:majority-condition} holds, and the test of \cref{app:PH1:thm4} has a constant term exponent and saves $t=\Omega(d\beta^{h}/h^2)$ in the exponent of $m$.
This saving is not a constant fraction of $d$ when $h$ grows.
\item Suppose that every partition of the input has at least $\delta d$ blocks of size at most a fixed $h$, for a fixed $\delta>0$, and that every block has at most $(1-\zeta)d$ groups, for a fixed $\zeta>0$.
There are constants $c,\epsilon>0$ such that the test of \cref{app:PH1:thm4} uses $\poly(N,d)\,m^{(1-\epsilon)d}$ operations for all sufficiently large $d$ whenever $\ln K\le cd$.
If $K>e^{cd}$ and $\ln m=o(d)$, listing all coefficients uses $N^{o(d)}\,m^{(1-\epsilon)d}$ operations, because $m^{\epsilon d}\le N^{\epsilon\ln(m)/c}$.
In this last case the dependence on $N$ is not polynomial for all alphabets.
\end{enumerate}
\end{corollary}

\begin{proof}
For (i) let $1\le j\le h$ and put $j'=\floor{j/2}+1$, so that $j'>j/2$ and $0<j'-j/2\le1$.
The largest binomial coefficient $\binom{j}{\floor{j/2}}$ is at least $2^{j}/(j+1)$, because the $j+1$ binomial coefficients add up to $2^{j}$.
The ratio $\binom{j}{j'}/\binom{j}{\floor{j/2}}=(j-\floor{j/2})/(\floor{j/2}+1)$ is $1$ for odd $j$ and $j/(j+2)\ge1/2$ for even $j$, so $\binom{j}{j'}\ge2^{j}/(2(j+1))$.
Moreover
\[
q^{j'}(1-q)^{j-j'}=\bigl(q(1-q)\bigr)^{j/2}\Bigl(\frac{q}{1-q}\Bigr)^{j'-j/2}\ge\bigl(q(1-q)\bigr)^{j/2}\,\frac{q}{1-q} ,
\]
since $q<\alpha<1/\omega<1/2$ makes the base $q/(1-q)$ smaller than one and the exponent is at most one.
Hence
\[
\Pr\bigl[\mathrm{Bin}(j,q)>j/2\bigr]\ge\binom{j}{j'}q^{j'}(1-q)^{j-j'}\ge\frac{q}{2(1-q)}\cdot\frac{\bigl(2\sqrt{q(1-q)}\bigr)^{j}}{j+1}=\frac{c_q\,\beta^{j}}{j+1} .
\]
Since $q\neq1/2$ we have $4q(1-q)<1$, so $\beta<1$, and the right side decreases with $j$.
Taking the minimum over $j\le h$ gives (i).

For (ii), a partition whose blocks have at most $h$ groups has at least $\ceil{d/h}$ blocks, so $r_0=\ceil{d/h}$ is admissible, and $\mu=r_0b_h\ge(d/h)\,c_q\beta^{h}/(h+1)$ by (i).
If $h\le a\ln d$, then $\beta^{h}=e^{-h(-\ln\beta)}\ge d^{-a(-\ln\beta)}$ and $h(h+1)=O(\log^2d)$, which gives the lower bound on $\mu$.
Its exponent $1-a(-\ln\beta)$ is positive, so $\mu\to\infty$.
If $\ln K\le\mu/16$, then $K\,e^{-\mu/8}\le e^{-\mu/16}$, which is less than $1/2$ for large $\mu$, and $e^{-2(\alpha-q)^2d}<1/2$ for large $d$.
So \eqref{eq:PH1:majority-condition} holds.
In the bound of \cref{app:PH1:thm4} we have $H\le h=O(\log d)$, the exponent $\omega\alpha d+1$ is at most $(1-\epsilon_0)d$ for a fixed $\epsilon_0>0$ and large $d$, and $t\ge\mu/2-1$.
For large $d$ the largest term is therefore $m^{d-t}$, and the saving is $t=\Omega(d\beta^{h}/h^{2})$.
The factor in front of the powers of $m$ is a polynomial in $N$ and $d$ of fixed degree.

For (iii) take $r_0=\ceil{\delta d}$, so that $\mu\ge\delta b_hd$, and $c=\delta b_h/16$.
If $\ln K\le cd$, then $K\,e^{-\mu/8}\le e^{-\delta b_hd/16}$, and \eqref{eq:PH1:majority-condition} holds for large $d$.
The bound of \cref{app:PH1:thm4} is then at most $\poly(N,d)\,(m^{(1-\zeta)d}+m^{\omega\alpha d+1}+m^{d-\delta b_hd/2+1})$, which is $\poly(N,d)\,m^{(1-\epsilon)d}$ for any $\epsilon<\min(\zeta,1-\omega\alpha,\delta b_h/2)$ and large $d$, since the additive constants in the exponents are absorbed.
If $K>e^{cd}$, then $N\ge K>e^{cd}$, so $d<\ln(N)/c$ and $m^{\epsilon d}=e^{\epsilon d\ln m}\le N^{\epsilon\ln(m)/c}$.
Listing all $m^{d}$ coefficients from the tables costs $O(N\,d\,m^{d})$ operations, which is $N^{1+\epsilon\ln(m)/c}\,d\,m^{(1-\epsilon)d}$, and the exponent of $N$ is $o(d)$ when $\ln m=o(d)$.
\end{proof}

Neither the hypothesis of part (iii) nor the saving of part (ii) is available for arbitrary families of balanced bipartitions.
A bipartition has only two blocks, and the probability that a block of size about $d/2$ is read by a strict majority, when each group is read with a probability $q<1/2$, is exponentially small in $d$.

\subsubsection{Cuts near a template and small blocks}
\label{sec:app:PH1:templates}

The rest of this subsection proves the result on templates that is mentioned after \cref{src:10.4:thm1}.
Its input is a mixed family of partitions of two kinds.
A partition of the first kind has many small blocks, like the partitions of \cref{sec:src:10.6}.
A partition of the second kind is close to one of a few supplied sets of groups, which we call templates: some union of its blocks differs from a template in few groups.
A typical partition of the second kind is a bipartition whose sides are close to the two sides of a template.
The number of distinct partitions of either kind is not restricted, and neither is the way in which they cross.
The theorem gives a zero test whose cost depends polynomially on the number of terms, at every degree and over every alphabet.

The method is the contraction with folded rank condensers of \cref{sec:src:10.3,sec:src:10.4}.
The condenser with two sides needs a cut across which every term has low rank.
For a partition product along $\pi$ and a cut $A\mid A^c$ of the groups this rank is at most $v^{C_\pi(A)}$, by the argument of \cref{src:10.3:cor1}, where $v$ is the alphabet.
We write
\[
D_\pi(A)=\sum_{B\in\pi}\Bigl\lvert\,\abs{B\cap A}-\tfrac12\abs{B}\Bigr\rvert
\]
for the sum of the deviations of the blocks of $\pi$ from an even split by $A$.
Since $\min(x,k-x)=k/2-\abs{x-k/2}$, a partition $\pi$ of $n$ coordinates satisfies
\begin{equation}\label{eq:PH1:crossing-deficit}
C_\pi(A)=\frac n2-D_\pi(A) .
\end{equation}
So a cut has the required property when $D_\pi(A)$ is a fixed fraction of $n$ for every partition of the input.
On a set of $O(\log N)$ groups such a cut exists for every mixed family of the two kinds.
It is found by trying all cuts, which costs a polynomial in $N$.
For large degrees the groups are therefore divided into balanced chunks of $O(\log N)$ groups, as in \cref{src:10.1:lem1}, and every chunk gets its own cut and its own family of probes.
For small degrees the digits of all groups are contracted in batches, as in \cref{src:10.2:lem2}, and a single cut of the digits of a batch is needed.
There a block of bounded size consists of many digits, and a random cut of the digits would split it almost evenly.
A cut that gives the groups of a fixed small set more than half of their digits, and the other groups slightly less than half, avoids this.

\begin{definition}\label{app:PH1:def2}
Fix a constant $0<\delta_0<1/2$ and an integer $b\ge1$.
A template is a set $S$ of groups with $\delta_0d\le\abs{S}\le(1-\delta_0)d$; the templates are supplied together with the input.
For $\lambda>0$ we say that a partition $\pi$ of the groups is within $\lambda d$ of the template $S$ if some union $U$ of blocks of $\pi$ satisfies $\abs{U\triangle S}\le\lambda d$.
A block is small if it has at most $b$ groups, and the small-block mass of $\pi$ is the number of groups that lie in small blocks of $\pi$.
A template $S$ defines the reference cut $S\mid S^c$.
The choice of the side of this cut that is called $S$ is the orientation of the template.
\end{definition}

\begin{remark}\label{app:PH1:rem4}
Let $\pi$ be a partition and $S$ a set of groups.
For a union $U$ of blocks of $\pi$, a block $B\subseteq U$ contributes $\abs{B\setminus S}$ to $\abs{U\triangle S}$, and a block $B$ outside $U$ contributes $\abs{B\cap S}$.
Hence $\abs{U\triangle S}\ge C_\pi(S)$, with equality for the union $U_{\pi,S}$ of the blocks $B$ with $\abs{B\cap S}>\abs{B}/2$.
So $\pi$ is within $\lambda d$ of $S$ if and only if $C_\pi(S)\le\lambda d$, and the nearest union $U_{\pi,S}$ is computed by including a block exactly when a strict majority of it lies in $S$.
Since $C_\pi(S^c)=C_\pi(S)$, a partition is within $\lambda d$ of $S$ if and only if it is within $\lambda d$ of $S^c$.
The hypothesis of the next theorem therefore does not depend on the orientations of the templates.
The algorithm uses the supplied sets as they are, it does not need to be told which partitions are of which kind, and it computes the nearest unions itself.
\end{remark}

\begin{theorem}\label{app:PH1:templates}
Fix a prime $p$, constants $0<\eta<1$, $0<\delta<1$ and $0<\delta_0<1/2$, and integers $b\ge1$ and $K\ge1$.
There are constants $\lambda>0$ and $\epsilon>0$, which depend only on $p,\eta,\delta,\delta_0,b,K$, with the following property.
Let $F$ be a sum of $N$ partition products over $\F_p$ on $d$ groups of alphabet $[m]$, $m\ge2$, with explicit tables and with all blocks of at most $(1-\eta)d$ groups.
Let templates $S_1,\dots,S_K$ be supplied, and suppose that every partition of the input satisfies at least one of the following two conditions.
\begin{enumerate}[label=(\alph*)]
\item Its small-block mass is at least $\delta d$.
\item It is within $\lambda d$ of one of the templates.
\end{enumerate}
Then there is a deterministic zero test with witness, which returns a coefficient of the original input, with running time
\[
\poly(N,d,\log(2m))\,m^{(1-\epsilon)d} ,
\]
where the degree of the polynomial depends only on the fixed constants.
There is no restriction on the ratio $d/\log N$, on the number of distinct partitions of either kind, or on the alphabet.
\end{theorem}

For $d=1$ no block satisfies the bound $(1-\eta)d$ on its size, so the inputs of the theorem have $d\ge2$.
Every block is a proper subset of the groups.
The statement is uniform: there is no advice, and the field, the cuts and the probes are constructed within the stated time.

Three lemmas prepare the proof.
The first one gives the common cut on a set of $O(\log N)$ groups.
Its proof chooses a random fractional cut that gives every template a definite surplus or deficit, and then a random cut with these probabilities.
A union near a template inherits the surplus, and a small block lies entirely on one side of the cut with a probability that is bounded below.

\begin{lemma}\label{app:PH1:lem14}
Let $K,b\ge1$ be integers and $0<\delta_0<1/2$, $0<\delta<1$, and put
\[
\mu_1=\frac{\delta_0(1-\delta_0)}{16K^2},\qquad\gamma_1=\min\Bigl\{\frac{\mu_1}{4},\ \frac{4^{-b}\delta}{4b}\Bigr\},\qquad\lambda_1=\frac{\mu_1}{4} .
\]
There is a constant $C_1$, depending only on $K,b,\delta_0,\delta$, with the following property.
Let $V$ be a set of $n\ge C_1\log_2(N+2)$ groups, let $S_1,\dots,S_K\subseteq V$ satisfy $\delta_0n\le\abs{S_j}\le(1-\delta_0)n$, and let $\pi_1,\dots,\pi_N$ be partitions of $V$.
Suppose that every $\pi_a$ has small-block mass at least $\delta n$ at the threshold $b$, or has a union $U$ of blocks with $\abs{U\triangle S_j}\le\lambda_1n$ for some $j$.
Then there is a set $A\subseteq V$ with
\[
\Bigl\lvert\,\abs{A}-\frac n2\Bigr\rvert\le\frac{\gamma_1n}{4}\qquad\text{and}\qquad C_{\pi_a}(A)\le\frac n2-\gamma_1n\quad\text{for every }a .
\]
\end{lemma}

\begin{proof}
Step 1: a fractional cut with a margin at every template.
For a template $S_j$ let $\mathbf{v}_j\in\R^{V}$ be the vector with the entries $1-\abs{S_j}/n$ on $S_j$ and $-\abs{S_j}/n$ outside $S_j$.
Its entries sum to zero and have absolute value at most one, and
\[
\norm{\mathbf{v}_j}^2=\abs{S_j}\Bigl(1-\frac{\abs{S_j}}{n}\Bigr)^2+\bigl(n-\abs{S_j}\bigr)\frac{\abs{S_j}^2}{n^2}=\frac{\abs{S_j}\,(n-\abs{S_j})}{n}\ge\delta_0(1-\delta_0)\,n .
\]
Choose real numbers $c_1,\dots,c_K$ independently and uniformly in $[-1,1]$, and put
\[
y_i=\frac12+\frac{1}{4K}\sum_{j=1}^{K}c_j\,\mathbf{v}_j(i)\qquad(i\in V).
\]
Then $y_i\in[1/4,3/4]$ and $\sum_iy_i=n/2$.
For a template $S_j$, the sum $\sum_{i\in S_j}(y_i-1/2)$ is affine in $c_j$ with the coefficient $(4K)^{-1}\sum_{i\in S_j}\mathbf{v}_j(i)=(4K)^{-1}\norm{\mathbf{v}_j}^2$.
So, conditionally on the $c_\ell$ with $\ell\neq j$, it is uniformly distributed on an interval of length $\norm{\mathbf{v}_j}^2/(2K)\ge\delta_0(1-\delta_0)n/(2K)$.
The probability that its absolute value is less than $\mu_1n$ is at most
\[
\frac{2\mu_1n}{\delta_0(1-\delta_0)n/(2K)}=\frac{4K\mu_1}{\delta_0(1-\delta_0)}=\frac{1}{4K} .
\]
By a union bound over the $K$ templates, with probability at least $3/4$ all these sums have absolute value at least $\mu_1n$.
We fix such numbers $y_i$.
This use of real numbers is only an argument for existence, and the algorithm never computes the $y_i$.

Step 2: a random cut.
Put every $i\in V$ into $A$ independently with probability $y_i$.
For a fixed set $Z\subseteq V$ the number $\abs{A\cap Z}$ is a sum of at most $n$ independent variables with values in $\{0,1\}$.
As in Step~1 of the proof of \cref{app:PH1:thm4}, each of these variables satisfies $\mathbb{E}\,e^{\lambda(Y-\mathbb{E}Y)}\le e^{\lambda^2/8}$ for every real $\lambda$, and Markov's inequality, applied with $\lambda=\pm4x/\abs{Z}$, gives
\[
\Pr\Bigl[\,\bigl\lvert\,\abs{A\cap Z}-\mathbb{E}\abs{A\cap Z}\bigr\rvert>x\Bigr]\le2e^{-2x^2/n}\qquad(x>0).
\]
With $x=\mu_1n/2$ for the $K$ templates and $x=\gamma_1n/4$ for $Z=V$, the probability that some template has $\bigl\lvert\abs{A\cap S_j}-\sum_{i\in S_j}y_i\bigr\rvert>\mu_1n/2$, or that $\bigl\lvert\abs{A}-n/2\bigr\rvert>\gamma_1n/4$, is at most
\[
2K\,e^{-2(\mu_1/2)^2n}+2\,e^{-2(\gamma_1/4)^2n} .
\]
Suppose that neither happens, and let $\pi$ have a union $U$ of blocks with $\abs{U\triangle S_j}\le\lambda_1n$.
By Step~1, $\bigl\lvert\abs{A\cap S_j}-\abs{S_j}/2\bigr\rvert\ge\mu_1n-\mu_1n/2=\mu_1n/2$.
Passing from $S_j$ to $U$ changes the quantity $\abs{A\cap Z}-\abs{Z}/2$ by at most $1/2$ for each element of $U\triangle S_j$, so
\[
\Bigl\lvert\,\abs{A\cap U}-\frac{\abs{U}}{2}\Bigr\rvert\ge\frac{\mu_1n}{2}-\frac{\lambda_1n}{2}=\frac{3\mu_1n}{8} .
\]
Since $U$ is a union of blocks, the triangle inequality gives $D_\pi(A)\ge\bigl\lvert\abs{A\cap U}-\abs{U}/2\bigr\rvert\ge3\mu_1n/8\ge\gamma_1n$.

Let now $\pi$ have small-block mass at least $\delta n$.
Its small blocks cover at least $\delta n$ groups and have at most $b$ groups each, so there are at least $L_0=\delta n/b$ of them.
A small block $B$ lies entirely in $A$ with probability $\prod_{i\in B}y_i\ge4^{-b}=:q$, and these events are independent for different blocks.
Let $Y$ be the number of small blocks of $\pi$ that lie entirely in $A$, and let $L'\ge L_0$ be the number of small blocks.
Markov's inequality applied to $e^{-Y}$ gives
\[
\Pr\bigl[Y<qL_0/2\bigr]\le e^{qL_0/2}\,\mathbb{E}\,e^{-Y}\le e^{qL_0/2}\bigl(1-q(1-e^{-1})\bigr)^{L'}\le e^{-qL_0(1-e^{-1}-1/2)}\le e^{-qL_0/8} ,
\]
since $1-e^{-1}-1/2>1/8$.
A block that lies entirely in $A$ contributes $\abs{B}/2\ge1/2$ to $D_\pi(A)$.
So if $Y\ge qL_0/2$, then $D_\pi(A)\ge qL_0/4=4^{-b}\delta n/(4b)\ge\gamma_1n$.
By a union bound over at most $N$ partitions of this kind, all of them satisfy $Y\ge qL_0/2$ except with probability at most $N\,e^{-4^{-b}\delta n/(8b)}$.

The total failure probability
\[
2K\,e^{-\mu_1^2n/2}+2\,e^{-\gamma_1^2n/8}+N\,e^{-4^{-b}\delta n/(8b)}
\]
is less than one when $n\ge C_1\log_2(N+2)$ and $C_1$ is large enough in terms of $K,b,\delta_0,\delta$.
For a cut $A$ without failures every partition has $D_{\pi_a}(A)\ge\gamma_1n$, and \eqref{eq:PH1:crossing-deficit} gives $C_{\pi_a}(A)\le n/2-\gamma_1n$.
\end{proof}

The second lemma replaces the random cut by a cut that is computed from integer counts, so that it survives the replication of every group by many digits.
Every proper subset of at most $b$ groups gets a margin, and not only the blocks of a list.
For this the weights are skewed: a set of about $d/(2b+1)$ groups gets the weight $1/4$, and every other group a small negative weight.

\begin{lemma}\label{app:PH1:lem15}
Let $K,b\ge1$ be integers and $0<\delta_0<1/2$, $0<\delta<1$, and put
\[
\kappa=\frac{1}{32(b+1)},\qquad\tau=\frac{\kappa}{4b},\qquad\nu=\frac{\tau\,\delta_0(1-\delta_0)}{4K^2},\qquad\gamma_2=\min\Bigl(\frac{\kappa\delta}{2b},\frac\nu2\Bigr) .
\]
Let $d\ge2$, let $S_1,\dots,S_K\subseteq[d]$ satisfy $\delta_0d\le\abs{S_j}\le(1-\delta_0)d$, and let $\Pi$ be a list of partitions of $[d]$ whose blocks are proper subsets of $[d]$.
Suppose that every partition in $\Pi$ has small-block mass at least $\delta d$ at the threshold $b$, or has a union $U$ of blocks with $\abs{U\triangle S_j}\le\nu d/2$ for some $j$.
\begin{enumerate}[label=(\roman*)]
\item There is a vector $\mathbf{w}\in[-1/2,1/2]^{d}$ with $\sum_i\mathbf{w}_i=0$ such that $\bigl\lvert\sum_{i\in B}\mathbf{w}_i\bigr\rvert\ge3\kappa/4$ for every nonempty proper subset $B\subset[d]$ with at most $b$ elements, and $\bigl\lvert\sum_{i\in U}\mathbf{w}_i\bigr\rvert\ge3\nu d/4$ for every union $U$ of blocks of a partition in $\Pi$ with $\abs{U\triangle S_j}\le\nu d/2$ for some $j$.
\item Let $a\ge\max(4b/\kappa,4/\nu)$ be an integer, put $n=ad$, and let the set of bits be $[d]\times[a]$, where $\{i\}\times[a]$ are the $a$ bits of group $i$.
A partition $\pi$ of $[d]$ induces the partition of the bits into the sets $B\times[a]$, $B\in\pi$.
Then there is a set $A$ of $\floor{n/2}$ bits such that every partition induced by a member of $\Pi$ satisfies $D(A)\ge\gamma_2n$, and hence has crossing exponent at most $n/2-\gamma_2n$ at $A$.
\end{enumerate}
\end{lemma}

\begin{proof}
Step 1: the skewed vector.
Let $P_0\subseteq[d]$ be a set of $\floor{d/(2b+1)}$ groups if $d\ge4b+2$, and a set of one group otherwise.
Put $\sigma=\abs{P_0}/d$ and
\[
\mathbf{u}_i=\frac14\ \ (i\in P_0),\qquad\mathbf{u}_i=-\frac{\sigma}{4(1-\sigma)}\ \ (i\notin P_0).
\]
Then $\sum_i\mathbf{u}_i=\sigma d/4-(1-\sigma)d\,\sigma/(4(1-\sigma))=0$.
In the first case $\sigma\le1/(2b+1)\le1/3$, and in the second case $\sigma=1/d\le1/2$, so $\abs{\mathbf{u}_i}\le1/4$.

We claim that $\bigl\lvert\sum_{i\in B}\mathbf{u}_i\bigr\rvert\ge\kappa$ for every nonempty proper subset $B$ with at most $b$ elements.
Write $l=\abs{B}$ and $k=\abs{B\cap P_0}$; then
\[
\sum_{i\in B}\mathbf{u}_i=\frac{k}{4}-\frac{(l-k)\,\sigma}{4(1-\sigma)}=\frac{k-\sigma l}{4(1-\sigma)} .
\]
Suppose $d\ge4b+2$.
Then $\abs{P_0}\ge d/(2b+1)-1\ge d/(2(2b+1))$, so $1/(4b+2)\le\sigma\le1/(2b+1)$.
If $k=0$, the absolute value is $\sigma l/(4(1-\sigma))\ge\sigma/4\ge1/(16b+8)\ge\kappa$.
If $k\ge1$, then $k-\sigma l\ge1-b/(2b+1)>1/2$, and the value is at least $1/8\ge\kappa$.
Suppose $d<4b+2$, so that $P_0$ has one element and the other entries are $-1/(4(d-1))$.
If $B$ avoids $P_0$, the absolute value is $l/(4(d-1))$.
If $B$ contains $P_0$, it omits at least one other group because it is proper, and the value is $1/4-(l-1)/(4(d-1))\ge1/(4(d-1))$.
In both cases it is at least $1/(4(d-1))>\kappa$, because $d-1<8(b+1)$.

Step 2: the templates.
For real numbers $c_1,\dots,c_K\in[-1,1]$ put
\[
\mathbf{w}'_i=\frac{\tau}{K}\sum_{j=1}^{K}c_j\Bigl([i\in S_j]-\frac{\abs{S_j}}{d}\Bigr) ,
\]
where $[i\in S_j]$ is $1$ or $0$.
Then $\sum_i\mathbf{w}'_i=0$ and $\abs{\mathbf{w}'_i}\le\tau$.
The sum $\sum_{i\in S_j}(\mathbf{u}_i+\mathbf{w}'_i)$ is affine in $c_j$ with the coefficient $(\tau/K)\abs{S_j}(1-\abs{S_j}/d)\ge\tau\delta_0(1-\delta_0)d/K$, and the term $\sum_{i\in S_j}\mathbf{u}_i$ is a fixed offset.
If the $c_j$ are independent and uniform in $[-1,1]$, then, conditionally on the $c_\ell$ with $\ell\ne j$, this sum is uniform on an interval of length at least $2\tau\delta_0(1-\delta_0)d/K$.
It lies in the open interval of radius $\nu d$ around zero with probability at most
\[
\frac{2\nu d}{2\tau\delta_0(1-\delta_0)d/K}=\frac{1}{4K} .
\]
A union bound over the $K$ templates shows that some choice of the $c_j$ gives
\[
\Bigl\lvert\sum_{i\in S_j}(\mathbf{u}_i+\mathbf{w}'_i)\Bigr\rvert\ge\nu d\qquad\text{for all }j .
\]
Put $\mathbf{w}=\mathbf{u}+\mathbf{w}'$.
Then $\sum_i\mathbf{w}_i=0$ and $\abs{\mathbf{w}_i}\le1/4+\tau\le1/2$.
A nonempty proper subset $B$ with at most $b$ elements satisfies $\bigl\lvert\sum_{i\in B}\mathbf{w}_i\bigr\rvert\ge\kappa-b\tau=3\kappa/4$.
A set $U$ with $\abs{U\triangle S_j}\le\nu d/2$ satisfies $\bigl\lvert\sum_{i\in U}\mathbf{w}_i\bigr\rvert\ge\nu d-\abs{U\triangle S_j}/2\ge3\nu d/4$, because every entry of $\mathbf{w}$ has absolute value at most $1/2$.
This proves (i).

Step 3: rounding on the replicated groups.
Put $y_i=1/2+\mathbf{w}_i\in[0,1]$, so that $\sum_iay_i=n/2$.
The sum of the numbers $\floor{ay_i}$ is an integer that is at most $n/2$, hence at most $\floor{n/2}$, and the sum of the numbers $\ceil{ay_i}$ is at least $\floor{n/2}$.
Starting from the floors and raising the entries $ay_i$ that are not integers to their ceilings one at a time, we obtain integers $A_i\in[0,a]$ with $\abs{A_i-ay_i}<1$ and $\sum_iA_i=\floor{n/2}$.
Let $A$ consist of any $A_i$ bits of group $i$, for every $i$.

A block $B\times[a]$ of an induced partition has $\abs{A\cap(B\times[a])}-a\abs{B}/2=\sum_{i\in B}(A_i-a/2)$, and
\[
\Bigl\lvert\sum_{i\in B}(A_i-a/2)-a\sum_{i\in B}\mathbf{w}_i\Bigr\rvert<\abs{B} .
\]
Let $\pi\in\Pi$ have small-block mass at least $\delta d$.
It has at least $\delta d/b$ small blocks, which are proper subsets of at most $b$ groups.
Each of them has
\[
\Bigl\lvert\sum_{i\in B}(A_i-a/2)\Bigr\rvert\ge\frac{3a\kappa}{4}-b\ge\frac{a\kappa}{2} ,
\]
because $a\ge4b/\kappa$.
So $D(A)\ge(\delta d/b)(a\kappa/2)=(\kappa\delta/(2b))\,n$ for the induced partition.
Let $\pi\in\Pi$ have a union $U$ of blocks with $\abs{U\triangle S_j}\le\nu d/2$.
Then
\[
\Bigl\lvert\sum_{i\in U}(A_i-a/2)\Bigr\rvert\ge\frac{3a\nu d}{4}-\abs{U}\ge\frac{3a\nu d}{4}-d\ge\frac{a\nu d}{2} ,
\]
because $a\ge4/\nu$.
Since $U\times[a]$ is a union of blocks of the induced partition, the triangle inequality gives $D(A)\ge a\nu d/2=(\nu/2)\,n$.
In both cases $D(A)\ge\gamma_2n$, and \eqref{eq:PH1:crossing-deficit} gives the crossing exponent.
\end{proof}

The margin of \cref{app:PH1:lem15} holds for every proper subset of at most $b$ groups, and not only for the blocks of the given list.
For bipartitions with two large sides it gives nothing.
The unequal magnitudes of the two weights are essential: a cut that is balanced on every group can split a perfect matching evenly in every pair.

The third lemma turns a cut of low crossing exponent into a family of probes.
It is the condenser with two sides, \cref{loc:S15a:fold-general} with $s=1$, together with the rank bound of \cref{src:10.3:cor1}.

\begin{lemma}\label{app:PH1:lem16}
Let $v\ge2$, let $V$ be a set of $n\ge2$ coordinates of alphabet $[v]$, and let $A\subset V$ be a nonempty proper subset whose larger side has at most $c_0$ coordinates, that is, $\max(\abs{A},n-\abs{A})\le c_0$.
Let $\Pi$ be a list of partitions of $V$ and $r\ge0$ a real number with $C_\pi(A)\le r$ for every $\pi\in\Pi$.
Let $E$ be a finite field with $\abs{E}>2v^{c_0}$ and $\omega$ a primitive element of $E$.
There is an explicit family of at most $2N\,v^{c_0+r}$ rank-one probes on $V$ over $E$ that hits every nonzero tensor over $E$ that is a sum of at most $N$ partition products along partitions in $\Pi$.
Given $E$ and $\omega$, it is constructed with a number of operations polynomial in $n$, $v$ and its size.
\end{lemma}

\begin{proof}
Let $C_0$ be the larger and $C_1$ the smaller of the two sets $A$ and $V\setminus A$, with $c'_0=\abs{C_0}\le c_0$ and $c'_1=\abs{C_1}$.
Consider a partition product $\prod_{B\in\pi}f_B$ with $\pi\in\Pi$, and its flattening across $C_1\mid C_0$.
The factor on $B$ is a matrix with $v^{\abs{B\cap C_1}}$ rows and $v^{\abs{B\cap C_0}}$ columns, so it is a sum of at most $v^{\min(\abs{B\cap C_1},\abs{B\cap C_0})}$ matrices of rank one.
Multiplying these expressions over the blocks writes the flattening of the product as a sum of at most $v^{C_\pi(A)}\le v^{r}$ matrices of rank one, as in the proof of \cref{src:10.3:cor1}.
A sum $T$ of at most $N$ such products has rank at most $R_1=\min\bigl(v^{c'_1},\floor{Nv^{r}}\bigr)$ across the cut, and $1\le R_1\le v^{c'_1}$.
Apply \cref{loc:S15a:fold-general} with $b=v$, $s=1$, the anchor $C_0$ and the chunk $C_1$.
There $D=(v^{c'_0}-1)+(v^{c'_1}-1)\le2v^{c'_0}-2$, so $\abs{E}>D+1$, and the family has at most
\[
(D+1)\,R_1\le2v^{c_0}\cdot N\,v^{r}
\]
rank-one probes.
It hits every nonzero $T$ of this kind.
Its members are the evaluations described in the proof of \cref{loc:S15a:fold-general}, at $D+1$ fixed elements of $E$ and $R_1$ powers of $\omega$.
\end{proof}

\begin{proof}[Proof of \cref{app:PH1:templates}]
Step 0: constants.
Let $\mu_1,\gamma_1,\lambda_1,C_1$ be the constants of \cref{app:PH1:lem14} for the parameters $K$, $b$, $\delta_0/2$ and $\delta/2$.
Let $\kappa,\nu,\gamma_2$ be the constants of \cref{app:PH1:lem15} for the parameters $K$, $b$, $\delta_0$ and $\delta$.
Put
\[
\lambda=\min\Bigl(\frac{\lambda_1}{2},\frac{\nu}{2}\Bigr),\qquad\zeta=\min\Bigl(\frac\eta4,\frac{\gamma_1}{2},\frac{\gamma_2}{2}\Bigr),\qquad\epsilon=\frac\zeta2 ,
\]
and choose a rational number $\alpha$ with $0<\alpha\le\min(\zeta/32,\delta_0/2,\delta/2,\lambda_1/2)$; then $\alpha<1/4$.
Let $c_\alpha$ be the constant of \cref{src:10.1:lem1} for this $\alpha$.
Let $C$ be a constant that is at least $C_1$, at least $c_\alpha(1+\log_2(K+3))$, at least $8/\gamma_1$ and at least $8/\gamma_2$, and put $s=\ceil{C\log_2(N+2)}$.
Put $m_*=\ceil{2^{16/\zeta}}$.
For $m\ge m_*$ we write the labels in binary digits: $v=2$, $L=\ceil{\log_2m}$, $M=2^{L}$, and the input is padded to the alphabet $[M]$ with zero entries at invalid labels, as in the proof of \cref{src:10.1:thm1}.
The padded tensor is zero if and only if $F$ is zero, and its nonzero coefficients have valid labels.
For $2\le m<m_*$ we use one digit of alphabet $v=m$, so that $L=1$ and $M=m$.
We write $(g,\ell)$ for the digit coordinate of group $g$ at level $\ell$.
Since $\zeta<\eta$, every block has at most $h\le(1-\eta)d\le(1-\zeta)d$ groups.

The proof distinguishes large degrees, $s\le\alpha d$, from small degrees, $s>\alpha d$.

Step 1: large degrees, the chunks.
Let $s\le\alpha d$.
For every distinct partition $\pi$ of the input we compute its small-block mass, and if it is at least $\delta d$, we let $E_\pi$ be the union of its small blocks.
For every template $S_j$ we compute $C_\pi(S_j)$.
If $C_\pi(S_j)\le\lambda d$ for some $j$, we take the least such $j$, let $U_\pi$ be the nearest union $U_{\pi,S_j}$ of \cref{app:PH1:rem4}, and put $M_\pi=U_\pi\triangle S_j$, so that $\abs{M_\pi}=C_\pi(S_j)\le\lambda d$.
By the hypothesis and \cref{app:PH1:rem4}, at least one of $E_\pi$ and $M_\pi$ is defined for every $\pi$.
Let $\Pi'$ be the list that consists of the distinct partitions of the input, of the bipartitions $S_j\mid S_j^c$ for $j=1,\dots,K$, and of the bipartitions $E_\pi\mid E_\pi^c$ and $M_\pi\mid M_\pi^c$ whenever these sets are defined.
A set that is empty or equal to $[d]$ gives the partition with the single block $[d]$.
The list has at most $3N+K$ members, and $s\ge c_\alpha\log_2(3N+K+2)$ by the choice of $C$.
\Cref{src:10.1:lem1}, applied to $\Pi'$ with the tolerance $\alpha$ and the chunk size $s$, gives disjoint chunks $P_1,\dots,P_J$ of $s$ groups and a leftover set $R$ with $\abs{R}\le2\alpha d$, such that
\begin{equation}\label{eq:PH1:template-balance}
\Bigl\lvert\,\abs{Z\cap P_i}-\frac{\abs{Z}\,s}{d}\Bigr\rvert\le\alpha s
\end{equation}
for every block $Z$ of every member of $\Pi'$ and every chunk $P_i$.
This takes time polynomial in $N$ and $d$.

Step 2: large degrees, a cut of every chunk.
Fix a chunk $P$, and let $\pi|_P$ denote the partition of $P$ into the nonempty sets $B\cap P$, $B\in\pi$.
By \eqref{eq:PH1:template-balance} for the blocks $S_j$, and since $\alpha\le\delta_0/2$,
\[
\frac{\delta_0}{2}\,s\le\abs{S_j\cap P}\le\Bigl(1-\frac{\delta_0}{2}\Bigr)s .
\]
If $E_\pi$ is defined, then $\abs{E_\pi\cap P}\ge(\delta-\alpha)s\ge\delta s/2$.
This set is covered by the sets $B\cap P$ with $B$ a small block of $\pi$, which are blocks of $\pi|_P$ with at most $b$ groups, so $\pi|_P$ has small-block mass at least $(\delta/2)s$.
If $M_\pi$ is defined, then $U_\pi\cap P$ is a union of blocks of $\pi|_P$, and
\[
\bigl\lvert(U_\pi\cap P)\triangle(S_j\cap P)\bigr\rvert=\abs{M_\pi\cap P}\le\Bigl(\frac{\abs{M_\pi}}{d}+\alpha\Bigr)s\le(\lambda+\alpha)\,s\le\lambda_1s .
\]
So \cref{app:PH1:lem14} applies to the set $P$ of $n=s\ge C_1\log_2(N+2)$ groups, the sets $S_j\cap P$ and the induced partitions $\pi_a|_P$.
It gives a set $A_P\subseteq P$ with
\[
\Bigl\lvert\,\abs{A_P}-\frac s2\Bigr\rvert\le\frac{\gamma_1s}{4},\qquad C_{\pi_a|_P}(A_P)\le\frac s2-\gamma_1s\quad\text{for every }a .
\]
The algorithm finds such a set by going through the $2^{s}$ subsets of $P$ and computing these crossing exponents for the at most $N$ induced partitions.
Since $2^{s}\le2(N+2)^{C}$, this takes time polynomial in $N$ and $d$ for all chunks together.
This search does not use the templates.

Step 3: large degrees, the field and the probes.
Let $E$ be the field with $p^{e}$ elements, where $p^{e}$ is the least power of $p$ that exceeds $2v^{s}$.
Since $v<m_*$ is bounded, $\abs{E}$ is polynomial in $N$.
An irreducible polynomial of degree $e$ over $\F_p$ and a primitive element $\omega$ of $E$ are found deterministically in time polynomial in $\abs{E}$, as in \cref{src:10.3:rem1}.
For a chunk $P$ and a level $\ell$, identify the coordinates $(g,\ell)$, $g\in P$, with the groups of $P$.
They have the alphabet $[v]$, the cut $A_P$ divides them into sides of at most $c_0=s/2+\gamma_1s/4$ coordinates, and every induced partition $\pi_a|_P$ has crossing exponent at most $r=s/2-\gamma_1s$ at $A_P$.
\Cref{app:PH1:lem16} gives a family $\Lambda_P$ of at most
\[
2N\,v^{(1-3\gamma_1/4)s}\le v^{(1-\gamma_1/2)s}\le v^{(1-\zeta)s}
\]
rank-one probes over $E$ on these coordinates.
The first inequality holds because $2N\le2^{2\log_2(N+2)}\le v^{\gamma_1s/4}$, by $s\ge(8/\gamma_1)\log_2(N+2)$.
The family hits every nonzero tensor over $E$ on these coordinates that is a sum of at most $N$ partition products along the partitions $\pi_a|_P$.
It depends neither on the level nor on any coefficients, so it is computed once for each chunk.
The families have $O(d\,v^{s})$ probes in total, each with $s$ vectors of length $v$, and this is polynomial in $N$ and $d$.

Step 4: large degrees, the contraction and its correctness.
The algorithm builds a tree of residual tensors as in the proof of \cref{src:10.1:thm1}.
The root is the padded input, with its entries regarded as elements of $E$.
A node is stored as $N$ partition products with the original partitions $\pi_a$, whose factor with index $(a,B)$ is a table over $E$ on the remaining digit coordinates of the groups of $B$.
The levels $\ell=1,\dots,L$ are processed in order.
At level $\ell$ the chunks are processed in order: every current node receives one child for each probe of $\Lambda_P$, its contraction with this probe on the coordinates $(g,\ell)$, $g\in P$.
Then the groups of $R$ are processed one at a time: every current node receives $v$ children, its slices at the $v$ values of $(g,\ell)$.
After level $L$ every node is a scalar, and the algorithm accepts if all of them are zero.

By \cref{src:10.1:lem3}(i) every node is again a sum of at most $N$ partition products along the original partitions, because the probes are rank one across the coordinates.
Consider a node and a chunk $P$ at level $\ell$, and fix values of all remaining digit coordinates other than $(g,\ell)$, $g\in P$.
The resulting slice of the node is a tensor over $E$ on these $s$ coordinates.
It is a sum of at most $N$ partition products along the partitions $\pi_a|_P$, in which a block $B$ with $B\cap P=\emptyset$ contributes a scalar factor that is absorbed into another factor.
So $\Lambda_P$ hits it if it is not zero, and by \cref{src:10.1:lem3}(ii) the node is zero if and only if all its children are zero.
For the slices along a leftover coordinate this is clear.
The families hit every nonzero tensor of the stated kind with entries in all of $E$, so this argument applies after arbitrary earlier contractions.
By induction the padded input, and hence $F$, is zero if and only if every leaf is zero.

Step 5: large degrees, the cost.
We write exponents in base $v$.
A completed level multiplies the number of branches by at most $v^{(1-\zeta)(d-\abs{R})+\abs{R}}\le v^{(1-\zeta+2\alpha)d}$.
Consider the moment after $\ell$ completed levels at which the chunks already processed at level $\ell+1$ contain $u$ groups.
The number of current branches is at most $v^{\ell(1-\zeta+2\alpha)d+(1-\zeta)u}$.
Every block $B$ of an input partition is a block of a member of $\Pi'$, so by \eqref{eq:PH1:template-balance} it has lost at least $\abs{B}u/d-\alpha u$ coordinates at level $\ell+1$, and a factor of a current node has at most
\[
v^{(L-\ell)\abs{B}-\abs{B}u/d+\alpha u}\le v^{(L-\ell)h-hu/d+\alpha u}
\]
entries, where we used $\abs{B}\le h$ and $L-\ell-u/d\ge0$.
To create the children for the next chunk, every factor of every current node is contracted with every probe of $\Lambda_P$ by direct summation.
The logarithm in base $v$ of the cost, apart from a factor polynomial in $N$, $d$, $L$ and $\log\abs{E}$, is at most
\[
\ell(1-\zeta+2\alpha)d+(L-\ell-1)h+h\Bigl(1-\frac ud\Bigr)+(1-\zeta+\alpha)u+(1-\zeta)s .
\]
Since $h\le(1-\zeta)d$, we have $h(1-u/d)+(1-\zeta+\alpha)u\le(1-\zeta)(d-u)+(1-\zeta+\alpha)u\le(1-\zeta+\alpha)d$, and $(L-\ell-1)h\le(L-\ell-1)(1-\zeta+2\alpha)d$, and $(1-\zeta)s\le\alpha d$.
So the expression is at most $L(1-\zeta+2\alpha)d$.
For the leftover groups of level $\ell+1$ we bound the tables by their sizes at $u=d-\abs{R}$ and ignore their further shrinking.
The number of branches then grows by at most $v^{\abs{R}}$, new children included, up to the constant factor $v$, and the same computation with $\abs{R}\le2\alpha d$ in place of $s\le\alpha d$ gives the bound $L(1-\zeta+3\alpha)d$.
There are at most $Ld$ stages.
Together with the preprocessing of Steps 1 to 3, which is polynomial in $N$ and $d$, the cost is
\[
\poly(N,d,L)\,M^{(1-\zeta+3\alpha)d} .
\]
If $v=m$, then $M=m$ and $1-\zeta+3\alpha\le1-\zeta/2$.
If $v=2$, then $M<2m$ and $2^{d}\le m^{\zeta d/16}$ because $m\ge m_*$, so $M^{(1-\zeta+3\alpha)d}\le m^{(1-\zeta+3\alpha+\zeta/16)d}\le m^{(1-\zeta/2)d}$, since $3\alpha\le3\zeta/32$.
In both cases the cost is $\poly(N,d,\log(2m))\,m^{(1-\epsilon)d}$.

Step 6: large degrees, the witness.
If a leaf is nonzero, the probe vectors on the path to it, together with the standard coordinate vectors chosen at the leftover coordinates, form a rank-one probe on all $dL$ digit coordinates whose contraction with the padded input is nonzero.
By \cref{src:10.1:lem4} at most $v\,dL$ further contractions replace its vectors by standard coordinate vectors, one coordinate at a time, while the contraction stays nonzero.
Each contraction is computed factor by factor from the original tables, at a cost polynomial in $N$, $d$ and $L$ times $M^{h}$.
The coordinate that is found is a nonzero coefficient of the padded tensor, so its labels are valid and it is a nonzero coefficient of $F$.

Step 7: small degrees.
Let $s>\alpha d$, so that $d<s/\alpha=O(\log(N+2))$.

If $2\le m<m_*$, we compute all $m^{d}$ coefficients of $F$ from the tables, with $O(N\,d\,m^{d})$ operations.
Here $m^{\epsilon d}\le2^{(16/\zeta)\epsilon d}=2^{8d}$, which is polynomial in $N$ because $d<s/\alpha$ and $s\le C\log_2(N+2)+1$.
So the cost is $\poly(N,d)\,m^{(1-\epsilon)d}$, and a nonzero coefficient is a witness.

Let $m\ge m_*$, so that $v=2$.
Put
\[
a=\max\Bigl(\Bigl\lceil\frac sd\Bigr\rceil,\Bigl\lceil\frac{4b}{\kappa}\Bigr\rceil,\Bigl\lceil\frac4\nu\Bigr\rceil\Bigr),\qquad n=ad .
\]
Then $s\le n\le s+(1+4b/\kappa+4/\nu)\,d$, so $n=O(\log(N+2))$ and $2^{n}$ is polynomial in $N$.
A full batch consists of $a$ consecutive binary digits of every group, $n$ digit coordinates in all, which we identify with $[d]\times[a]$.
An input partition $\pi$ induces the partition of these coordinates into the sets $B\times[a]$, $B\in\pi$.
Every block of an input partition is a proper subset of $[d]$, and every partition of the input has small-block mass at least $\delta d$ or is within $\lambda d\le\nu d/2$ of a template.
By \cref{app:PH1:lem15}(ii) there is a set $A$ of $\floor{n/2}$ coordinates of a batch at which every induced partition has crossing exponent at most $n/2-\gamma_2n$.
The algorithm finds such a set by going through the sets of $\floor{n/2}$ coordinates and computing the crossing exponents of the at most $N$ induced partitions, in time polynomial in $N$.
This search uses neither the templates nor the vector of \cref{app:PH1:lem15}.

Let $E$ be the field whose order is the least power of $p$ exceeding $2^{n+2}$, constructed as in Step~3.
\Cref{app:PH1:lem16} with $v=2$, $c_0=\ceil{n/2}\le n/2+1/2$ and $r=n/2-\gamma_2n$ gives a family of at most
\[
2N\,2^{n/2+1/2+n/2-\gamma_2n}=2^{3/2}N\,2^{(1-\gamma_2)n}\le2^{(1-\gamma_2/2)n}\le2^{(1-\zeta)n}
\]
rank-one probes, where the first inequality uses $2^{3/2}N\le2^{\gamma_2n/2}$, which holds because $n\ge s\ge(8/\gamma_2)\log_2(N+2)$.
It hits every nonzero tensor over $E$ on the $n$ coordinates of a batch that is a sum of at most $N$ partition products along the induced partitions.
The same family is used for every batch.

The schedule is that of the proof of \cref{src:10.2:lem2}.
The full batches are processed in order, and in a full batch every current node receives one child for each probe of the family, its contraction on the $n$ current digit coordinates.
A slice of a residual on the coordinates of a batch, at fixed values of all other remaining coordinates, is a sum of at most $N$ partition products along the induced partitions.
\Cref{src:10.1:lem3} applies even though a batch contains several coordinates of one group, because every probe vector depends on one coordinate and every group lies in one block of each term.
So branching over the family preserves the property of being zero.
The last batch, with fewer than $a$ digits of each group and therefore fewer than $n$ coordinates, is processed by branching on all values of its coordinates.
This covers the case $L<a$, in which there is no full batch.

After $j$ full batches the number of branches is at most $2^{(1-\zeta)jn}$, and every factor table has at most $2^{h(L-ja)}$ entries.
Forming the children for a further full batch, so that $(j+1)a\le L$, costs up to factors polynomial in $N$, $d$, $L$ and $\log\abs{E}$ at most
\[
2^{(1-\zeta)(j+1)n+h(L-ja)}\le2^{(1-\zeta)(j+1)ad+(1-\zeta)d(L-ja)}=2^{(1-\zeta)dL+(1-\zeta)n}\le2^{(1-\zeta)dL+n} .
\]
The last batch multiplies the bound for its parents by at most $2^{n}$.
Since $2^{n}$ is polynomial in $N$, the total cost is $\poly(N,d,L)\,2^{(1-\zeta)dL}=\poly(N,d,L)\,M^{(1-\zeta)d}$.
With $M<2m$ and $2^{d}\le m^{\zeta d/16}$ this is at most $\poly(N,d,\log(2m))\,m^{(1-\zeta/2)d}$.
A nonzero leaf gives a witness by \cref{src:10.1:lem4}, as in Step~6: every vector on a digit is replaced by one of the two standard coordinate vectors, at a cost polynomial in $N$, $d$, $L$ times $M^{h}$, and the coefficient that is found has valid labels.

Step 8: conclusion.
In all cases the algorithm is deterministic, returns a coefficient of $F$ on rejection, and runs in time $\poly(N,d,\log(2m))\,m^{(1-\epsilon)d}$ with $\epsilon=\zeta/2$.
The degree of the polynomial depends only on the fixed constants, through $C$, $\alpha$ and $\zeta$.
\end{proof}

The theorem needs the templates only in Step~1, where they make the chunks balanced for the templates and for the mismatch sets.
Without templates, a promise of the same kind is the fractional margin of \cref{src:10.4:def1}.
The next remark shows that the family of the theorem satisfies that promise, which is what \cref{src:10.4:thm1} uses.

\begin{remark}\label{app:PH1:rem5}
Let the input satisfy the hypothesis of \cref{app:PH1:templates}, with $\lambda\le\nu/2$, and let $\mathbf{w}$ be the vector of \cref{app:PH1:lem15}(i).
It is a fractional cut in the sense of \cref{src:10.4:def1}, with $\sum_i\mathbf{w}_i=0$ and $\mathbf{w}\in[-1/2,1/2]^{d}$.
A partition of the first kind has at least $\delta d/b$ small blocks, each a proper subset of at most $b$ groups, so its margin is $D_\pi(\mathbf{w})\ge(\delta d/b)(3\kappa/4)$.
A partition of the second kind has a union $U$ of blocks with $\abs{U\triangle S_j}\le\nu d/2$, so its margin is at least $\bigl\lvert\sum_{i\in U}\mathbf{w}_i\bigr\rvert\ge3\nu d/4$, by the triangle inequality over the blocks in $U$.
Hence every partition of the input has margin at least $\gamma d$ under $\mathbf{w}$, for every rational $0<\gamma\le\min(3\kappa\delta/(4b),3\nu/4)$.
So \cref{src:10.4:thm1} applies to these inputs without the templates.
Its term exponent is $O(\log(2d))$ in general and constant for large alphabets, while \cref{app:PH1:templates} has a constant term exponent for every alphabet and uses the templates.
\end{remark}

\begin{remark}\label{app:PH1:rem6}
The theorem does not cover arbitrary families of admissible partitions.
A bounded number of templates cannot approximate every family of balanced cuts, as the count of \cref{src:10.4:ex1} shows.
For bipartitions with two large sides the skewed margin of \cref{app:PH1:lem15} can be zero, so that lemma gives no common cut for unrestricted families of balanced cuts, and the Walsh bipartitions of \cref{src:10.4:prop2} admit no fixed common fractional margin.
\end{remark}

\subsection{Local compression scopes and induced exceptional cuts}\label{sec:app:PH2}

This subsection states in full and proves the third and the fourth row of \cref{tab:S15a:regimes}.
The input is a sum $F=\sum_{a=1}^{N}H_a$ of partition products $H_a=\prod_{B\in\pi_a}f_{a,B}$ on $d$ groups of alphabet $[m]$, as in \cref{src:10.1}.
The partitions $\pi_a$ of different terms may cross in any way.
What is assumed is that a few sets of groups are supplied at which the terms can be compressed.
A term is compressed at a set $P$ of groups when it is written as a short sum of products of a table on $P$ and a tensor on the complement of $P$.
This is possible when most blocks of its partition lie mostly inside $P$ or mostly outside $P$.
We call a set of groups that is used in this way a compression scope.
It need not be a block of any partition of the input.
If one compression scope serves all terms, the whole array has low rank across one cut of the groups.
In this subsection different terms are compressed at different scopes.

The third row of the table concerns compression scopes that are pairwise disjoint, or nested, or nested after some groups have been fixed.
For each scope we build a projection of the coefficient space.
It fixes every term that is compressed at this scope, and its value on a tensor is determined by the coefficients of the tensor on a small set of coordinates.
The arrangement of the scopes makes these projections commute.
For commuting projections a short identity, \cref{app:PH2:annihilator}, shows that $F$ is zero as soon as all the projections of $F$ are zero.
So the test evaluates $F$ on a few small sets of coordinates and does nothing else.
The fourth row concerns terms that have low rank across a supplied cut, or across cuts that only appear after earlier groups have been fixed.
Such terms are removed by interpolation at pivot coordinates of the input, and the terms that are left are handed to the tests for small-scope mass of \cref{sec:src:10.6}.

\Cref{app:PH2:scopes} treats the third row.
It begins with the tools that all its tests share: the deficit of a partition at a set, the short list of tables that compresses a term, the interpolation projection, and the identity for commuting projections.
The tests follow in order of generality.
Firstly, the scopes are disjoint, and a term may collect its saving from several scopes.
Secondly, the scopes become disjoint after a common set of groups has been fixed.
Thirdly, the same two situations are treated for integer inputs and an arbitrary modulus, with a circuit for the exact quotient.
Fourthly, the scopes are nested blocks of the terms; the projections then have to be repaired before they commute, and here too we obtain the quotient.
Fifthly, the scopes are nested sets that need not be blocks, and each carries a budget for the rank.
Sixthly, the scopes are nested after guard groups have been removed, and the guard groups of different scopes may overlap freely.
\Cref{app:PH2:exceptional} treats the fourth row.

All tests are uniform deterministic algorithms under an explicit promise on the supplied scopes.
None of them is a test for arbitrary admissible scopes, and no consequence for lower bounds is drawn from them.
When a test rejects, it returns a coordinate $u$ of the original input with $F[u]\neq0$, and each statement says where this coordinate is found.

We fix the notation for the whole subsection.
The groups are the elements of $[d]$, and every group has the alphabet $[m]$ with $m\ge2$.
For a set $S$ of groups, a label on $S$ is an element $x\in[m]^S$, and $x_{S'}$ is its part on a subset $S'\subseteq S$.
A coordinate is a label on $[d]$.
For a tensor $T$ on $S$ and a label $y$ on a subset $S'$ of $S$ we write $T(y,\cdot)$ or $T(\cdot,y)$ for the slice of $T$ at $y$, which is a tensor on $S\setminus S'$.
The letter $k$ denotes a field, which is arbitrary unless a statement says otherwise.
We write $V_S=k^{[m]^S}$ for the space of tensors on $S$, with the coordinate vectors $e_x$ for $x\in[m]^S$, and $e_x^*$ for the linear form $z\mapsto z[x]$.
For disjoint sets $S$ and $S'$ we identify $V_{S\cup S'}$ with $V_S\otimes V_{S'}$, so that $e_x\otimes e_{x'}$ is the coordinate vector of the label $(x,x')$.
A partition product is then the tensor product of its factors.
A linear map $X$ of $V_S$ also acts on $V_{S'}$ for every set $S'\supseteq S$, as $X\otimes\id$, and we use the same letter for this extension.
Two maps that act on disjoint sets of groups commute.
Over $\Z$ and over $\Z/n\Z$ we use the same notation for the free modules of tensors.
We write $P^c=[d]\setminus P$, and $h$ is a bound for the size of the blocks of the input.
In \cref{app:PH2:scopes} costs are counted in operations of the coefficient field or ring, and an entry of a supplied table is looked up in one operation.
Reading the input once costs $O(Nd\,m^{h})$ operations, since a term has at most $d$ factors.
Over a fixed finite field the bit cost is larger by a factor polynomial in $d\log(2m)$, which pays for the arithmetic on labels.

\subsubsection{Commuting projections on compression scopes}\label{app:PH2:scopes}

\Cref{tab:PH2:scopes} lists the tests of this part, with the hypothesis on the scopes and the cost.
The symbols are explained in the statements.
In every row $N$ is the number of supplied terms and $s$ is the number of scopes.
The power of $N$ is an absolute constant in the first row.
It is $O(q)$ in the next two rows, where $q\le s$ is the largest number of scopes that one term uses, and it is $O(s+1)$ in all rows in which a quotient is built or the scopes are nested.
In the rows with disjoint scopes the test evaluates single coefficients of $F$, and a witness is a coordinate on a pivot cylinder at which the coefficient is nonzero.
In the rows with nested scopes the test evaluates linear combinations of at most $(N+1)^{s}m^{r}$ coefficients, where $r$ is the sum of the rank budgets and $r=0$ for nested blocks, and a witness is a coordinate that occurs in a nonzero combination.

{\small\setlength{\LTcapwidth}{\textwidth}
\begin{longtable}{@{}>{\raggedright\arraybackslash}p{0.33\textwidth}>{\raggedright\arraybackslash}p{0.17\textwidth}>{\raggedright\arraybackslash}p{0.43\textwidth}@{}}
\caption{The tests by commuting projections. Each cost omits a factor polynomial in $d$, and in $\log(2M)$ where a modulus $M$ occurs.}
\label{tab:PH2:scopes}\\
\toprule
Compression scopes & Statement & Cost\\
\midrule
\endfirsthead
\toprule
Compression scopes & Statement & Cost\\
\midrule
\endhead
Disjoint; every term has deficit at least $\gamma d$ at one scope
& \cref{app:PH2:single}
& $N^{O(1)}\,m^{\max\{h,\,(1-\gamma)d\}}$\\
\addlinespace
Disjoint; deficits $b_i$ that add up to $\Delta$ over at most $q$ scopes of a term
& \cref{app:PH2:cumulative}
& $N^{O(1)}\bigl(m^{h}+\sum_i m^{3\abs{P_i}-2b_i}+(N+1)^{q}m^{d-\Delta}\bigr)$\\
\addlinespace
Disjoint after a set $E$ of groups has been fixed
& \cref{app:PH2:conditioned}
& $N^{O(1)}\bigl(m^{h}+\sum_i m^{\abs E+3\abs{P_i\setminus E}-2b_i'}+(N+1)^{q}m^{d-\Delta}\bigr)$\\
\addlinespace
The two preceding rows for integer inputs, with the quotient by a modulus $M$
& \cref{app:PH2:composite,app:PH2:composite-conditioned}
& the same sums, with the factor $(N+2)^{O(s+1)}$ in place of $N^{O(1)}$ and of $(N+1)^{q}$\\
\addlinespace
Laminar blocks of size at least $b$, over a field or over the integers with the quotient by $M$
& \cref{app:PH2:laminar}
& $(N+2)^{O(s+1)}\bigl(m^{h}+m^{d-b}\bigr)$\\
\addlinespace
Laminar sets with rank budgets
& \cref{app:PH2:budget}
& $(N+2)^{O(s+1)}\bigl(m^{h}+m^{\alpha}+m^{d-\beta}\bigr)$ with \eqref{eq:PH2:budget-exponents}\\
\addlinespace
Laminar after removal of guard groups; several scopes for one term
& \cref{app:PH2:guarded}
& $(N+2)^{O(s+1)}\bigl(m^{h}+m^{\alpha}+m^{d-\beta}\bigr)$ with \eqref{eq:PH2:guarded-exponents}\\
\bottomrule
\end{longtable}
}

\paragraph{Rank exponents, deficits and short lists.}
Let $\pi$ be a partition of $[d]$ and let $P$ be a set of groups.
A factor $f_B$ on a block $B\in\pi$ is a matrix whose rows are indexed by the labels on $B\cap P$ and whose columns are indexed by the labels on $B\setminus P$.
Its rank is at most $m$ to the power $\min\{\abs{B\cap P},\abs{B\setminus P}\}$.
Across the cut $P\mid P^c$ the rank of a partition product is the product of the ranks of its factors.
This leads to two numbers, the rank exponent and the deficit of $\pi$ at $P$:
\begin{equation}\label{eq:PH2:deficit}
w_\pi(P)=\sum_{B\in\pi}\min\{\abs{B\cap P},\abs{B\setminus P}\},\qquad
D_\pi(P)=\abs P-w_\pi(P)=\sum_{B\in\pi}\max\{0,\,2\abs{B\cap P}-\abs B\}.
\end{equation}
The two expressions for $D_\pi(P)$ agree, because $\abs P=\sum_{B}\abs{B\cap P}$ and
\[
\abs{B\cap P}-\min\{\abs{B\cap P},\abs{B\setminus P}\}=\max\{0,\,\abs{B\cap P}-\abs{B\setminus P}\}.
\]
A partition product with the partition $\pi$ has rank at most $m^{w_\pi(P)}=m^{\abs P-D_\pi(P)}$ across the cut.
So the deficit is the number of groups of $P$ that are saved in the exponent, compared with the bound $m^{\abs P}$ that holds for every tensor.
A block contributes to the deficit only if more than half of it lies in $P$, and a block inside $P$ contributes its full size.
In the language of \cref{src:10.4:def1}, the deficit is twice the sum of the positive deviations $\abs{B\cap P}-\abs B/2$ of the blocks, whereas the margin of the integral cut $P$ is the sum of the absolute values of all deviations.
For the term $a$ of the input we write $w_a(P)=w_{\pi_a}(P)$ and $D_a(P)=D_{\pi_a}(P)$.
Both numbers are computed from the supplied partitions alone.

The rank bound is realized by an explicit list of tables on $P$, and no rank has to be computed for it.
For each block we take coordinate vectors or columns of the supplied table, whichever are fewer.
The lemma is stated for a partition product on any set $U$ of groups, because it will also be applied to slices.

\begin{lemma}\label{app:PH2:short-list}
Let $U$ be a set of groups, let $H=\prod_{B\in\pi}f_B$ be a partition product on $U$ with factor tables over a commutative ring, and let $P\subseteq U$.
Put $w=\sum_{B\in\pi}\min\{\abs{B\cap P},\abs{B\setminus P}\}$.
There are an index set $\mathcal I$ with $m^{w}$ elements, tables $v_\iota$ on $P$ and tensors $W_\iota$ on $U\setminus P$, for $\iota\in\mathcal I$, such that
\begin{equation}\label{eq:PH2:expansion}
H=\sum_{\iota\in\mathcal I}v_\iota\otimes W_\iota .
\end{equation}
Moreover the following hold.
\begin{enumerate}[label=(\roman*)]
\item Each $v_\iota$ is a product, over the blocks $B$ that meet $P$, of a table on $B\cap P$ which is a coordinate vector or a slice $f_B(\cdot,y)$ at a label $y$ on $B\setminus P$.
\item Each $W_\iota$ is a partition product on $U\setminus P$.
Its factor on $B\setminus P$ is a slice $f_B(c,\cdot)$ at a label $c$ on $B\cap P$, or a coordinate vector.
\item All the tables $v_\iota$ are written out with $O(\abs U\,m^{\abs P+w})$ operations, where an operation is a multiplication in the ring or the lookup of an entry of a table $f_B$.
\end{enumerate}
In particular every slice $H(\cdot,y)$ at a label $y$ on $U\setminus P$ is a linear combination of the tables $v_\iota$.
\end{lemma}

We call $(v_\iota)_{\iota\in\mathcal I}$ the short list of $H$ at $P$, and \eqref{eq:PH2:expansion} the expansion of $H$ at $P$.
For $U=[d]$ and a term $H=H_a$ of the input the short list has $m^{w_a(P)}$ members.

\begin{proof}
Let $B\in\pi$, and write $B'=B\cap P$ and $B''=B\setminus P$.
If $\abs{B'}\le\abs{B''}$ we expand $f_B$ along the labels on $B'$,
\[
f_B=\sum_{c\in[m]^{B'}}e_c\otimes f_B(c,\cdot),
\]
and we put $\mathcal I_B=[m]^{B'}$, $v_{B,c}=e_c$ and $W_{B,c}=f_B(c,\cdot)$.
If $\abs{B'}>\abs{B''}$ we expand it along the labels on $B''$,
\[
f_B=\sum_{y\in[m]^{B''}}f_B(\cdot,y)\otimes e_y,
\]
and we put $\mathcal I_B=[m]^{B''}$, $v_{B,y}=f_B(\cdot,y)$ and $W_{B,y}=e_y$.
In both cases $\mathcal I_B$ has $m^{\min\{\abs{B'},\abs{B''}\}}$ elements and $f_B=\sum_{j\in\mathcal I_B}v_{B,j}\otimes W_{B,j}$.
A block that does not meet $P$ falls under the first case: there is one summand, with $v_{B,j}$ the scalar $1$ and $W_{B,j}=f_B$.
A block inside $P$ falls under the second case, with the one summand $f_B\otimes1$.

Let $\mathcal I=\prod_{B\in\pi}\mathcal I_B$, and for $\iota=(\iota_B)_{B}$ let
\[
v_\iota=\bigotimes_{B\in\pi}v_{B,\iota_B},\qquad W_\iota=\bigotimes_{B\in\pi}W_{B,\iota_B}.
\]
The nonempty sets $B'$ form a partition of $P$ and the nonempty sets $B''$ form a partition of $U\setminus P$.
So $v_\iota$ is a table on $P$ of the form (i), and $W_\iota$ is a partition product on $U\setminus P$ of the form (ii).
Multiplying the expansions of all factors gives
\[
H=\bigotimes_{B\in\pi}f_B=\sum_{\iota\in\mathcal I}\ \bigotimes_{B\in\pi}\bigl(v_{B,\iota_B}\otimes W_{B,\iota_B}\bigr)=\sum_{\iota\in\mathcal I}v_\iota\otimes W_\iota ,
\]
and $\abs{\mathcal I}=m^{w}$.
An entry of $v_\iota$ is a product of at most $\abs U$ numbers, each of which is $0$, $1$ or an entry of a table $f_B$.
There are $m^{w}$ tables with $m^{\abs P}$ entries each, which gives (iii).
Taking the slice of \eqref{eq:PH2:expansion} at $y$ gives $H(\cdot,y)=\sum_\iota W_\iota[y]\,v_\iota$.
\end{proof}

\paragraph{Interpolation projections.}
A space of tables is turned into a projection by a choice of pivots, in the sense of \cref{sec:src:8}.
These are coordinates at which the values of a table of the space determine the table.

\begin{lemma}\label{app:PH2:interp}
Let $X$ be a finite set and let $g_1,\dots,g_L$ be vectors in $k^X$ with span $W$.
With $O(\abs X\,L\,\min\{L,\abs X\})$ operations in $k$ one finds a set $I\subseteq X$ and vectors $\ell_v\in W$, for $v\in I$, with the following two properties.
\begin{enumerate}[label=(\roman*)]
\item For $v,v'\in I$ we have $\ell_v[v']=1$ if $v=v'$ and $\ell_v[v']=0$ otherwise.
\item The vectors $\ell_v$ form a basis of $W$.
Hence $\abs I=\dim W\le\min\{L,\abs X\}$, and every $z\in W$ satisfies $z=\sum_{v\in I}z[v]\,\ell_v$.
\end{enumerate}
\end{lemma}

We call $I$ a set of pivots for $W$ and $(\ell_v)_{v\in I}$ the interpolation basis at these pivots.

\begin{proof}
We go through $g_1,\dots,g_L$ and maintain a set $I$ and vectors $\ell_v$, $v\in I$, that satisfy (i) and span the same space as the vectors treated so far.
At the start $I$ is empty.
For the next vector $g$ we form
\[
g'=g-\sum_{v\in I}g[v]\,\ell_v ,
\]
which vanishes on $I$ by (i).
If $g'=0$, then $g$ lies in the span of the $\ell_v$ and nothing changes.
Otherwise we choose $v_0\in X$ with $g'[v_0]\neq0$.
Then $v_0\notin I$.
We put $\ell_{v_0}=g'/g'[v_0]$, we replace every earlier $\ell_v$ by $\ell_v-\ell_v[v_0]\,\ell_{v_0}$, and we add $v_0$ to $I$.
The new vector $\ell_{v_0}$ vanishes on the old set $I$ and has the entry $1$ at $v_0$.
The corrected vectors $\ell_v$ vanish at $v_0$ and keep their entries on the old set $I$.
So (i) holds again, and the span has been enlarged by $g$.

At the end the vectors $\ell_v$ span $W$.
If $z=\sum_vc_v\ell_v$, then evaluating at $v'\in I$ gives $c_{v'}=z[v']$ by (i).
This shows that the $\ell_v$ are independent and proves the formula in (ii).
One step costs $O(\abs X\,\abs I)$ operations, there are $L$ steps, and $\abs I\le\min\{L,\abs X\}$ throughout.
\end{proof}

With the notation of the lemma, the interpolation projection at the pivots $I$ is the map
\[
Q\colon k^X\to k^X,\qquad Qz=\sum_{v\in I}z[v]\,\ell_v .
\]
It is linear, its image is $W$, and it fixes every vector of $W$ by (ii), so that $Q^2=Q$.
Since the $\ell_v$ are independent, $Qz=0$ if and only if $z$ vanishes on $I$.

Now let $P$ be a set of groups, let $X=[m]^P$, and let $W$ be a subspace of $V_P$ with pivots $I$.
A tensor $T$ on $[d]$ is the sum of the products $e_x\otimes T(x,\cdot)$ over the labels $x$ on $P$, and $Qe_x$ equals $\ell_x$ for $x\in I$ and is zero otherwise.
So the extension of $Q$ to $V_{[d]}$ acts by
\begin{equation}\label{eq:PH2:Q-on-T}
QT=\sum_{v\in I}\ell_v\otimes T(v,\cdot).
\end{equation}
Thus $QT$ is determined by the coefficients $T[u]$ at the coordinates $u$ with $u_P\in I$.
We call the set of these coordinates the pivot cylinder of $P$.
It has $\abs I\,m^{d-\abs P}$ elements.
By \eqref{eq:PH2:Q-on-T}, $QT=0$ if and only if $T$ vanishes on the pivot cylinder, and $QT=T$ for every $T$ in $W\otimes V_{P^c}$.

\paragraph{The identity for commuting maps.}
The next lemma is the reason why projections that commute are useful.
It is stated for modules, so that it can be used over $\Z/n\Z$ as well.

\begin{lemma}\label{app:PH2:annihilator}
Let $V$ be a module over a commutative ring, and let $F=\sum_{a=1}^{N}H_a$ with $H_a\in V$.
Let $\Phi_1,\dots,\Phi_N$ be endomorphisms of $V$ that commute with each other and satisfy $\Phi_aH_a=H_a$ for every $a$.
Then
\begin{equation}\label{eq:PH2:annihilator}
\prod_{a=1}^{N}(\id-\Phi_a)\,F=0 .
\end{equation}
Consequently, if $\Phi_aF=0$ for every $a$, then $F=0$.
\end{lemma}

\begin{proof}
Fix a term $a'$.
The maps $\id-\Phi_a$ commute, so the product in \eqref{eq:PH2:annihilator} can be written with the factor $\id-\Phi_{a'}$ applied before the others, and $(\id-\Phi_{a'})H_{a'}=0$.
Hence the product annihilates every $H_{a'}$, and therefore it annihilates $F$.
If $\Phi_aF=0$ for every $a$, each factor $\id-\Phi_a$ fixes $F$, so the product fixes $F$, and \eqref{eq:PH2:annihilator} gives $F=0$.
\end{proof}

In the tests below the maps $\Phi_a$ are products of interpolation projections.
They are never applied to a tensor.
By \eqref{eq:PH2:Q-on-T} the condition $\Phi_aF=0$ is a condition on the coefficients of $F$ on pivot cylinders, and only these coefficients are computed.

\paragraph{Disjoint scopes and cumulative deficits.}
The first test uses compression scopes $P_1,\dots,P_s$ that are pairwise disjoint.
Interpolation projections on disjoint scopes commute, because they act on disjoint sets of groups.
A term need not have a large deficit at any single scope.
It may be compressed at several scopes at once, and then its deficits at these scopes add up.
The price is a factor $N$ for each scope that a term uses.

\begin{theorem}\label{app:PH2:cumulative}
Let $F=\sum_{a=1}^{N}H_a$ be a sum of partition products on $d$ groups of alphabet $[m]$, with explicit factor tables over a field $k$ and with all blocks of size at most $h$.
Let $P_1,\dots,P_s\subseteq[d]$ be pairwise disjoint nonempty sets with $\abs{P_i}\le d/3$, and let $b_1,\dots,b_s$ be integers with $1\le b_i\le\abs{P_i}$.
Let $\Delta\ge1$ be an integer, and for every term $a$ let $S_a\subseteq[s]$ be a set such that
\begin{equation}\label{eq:PH2:cumulative-hyp}
D_a(P_i)\ge b_i\quad\text{for all }i\in S_a,\qquad \sum_{i\in S_a}b_i\ge\Delta .
\end{equation}
Put $q=\max_a\abs{S_a}$, and say that the scope $P_i$ is used if $i$ lies in some $S_a$.
Then there is a deterministic zero test with witness of cost at most
\begin{equation}\label{eq:PH2:cumulative-cost}
\poly(N,d)\Bigl(m^{h}+\sum_{i\ \mathrm{used}}m^{3\abs{P_i}-2b_i}+(N+1)^{q}\,m^{d-\Delta}\Bigr)
\end{equation}
operations in $k$, where the polynomial has absolute exponents.
The test computes a set $I_i\subseteq[m]^{P_i}$ for every used scope and evaluates $F$ at the coordinates $u$ that satisfy $u_{P_i}\in I_i$ for all $i\in S_a$, for each of the sets $S_a$.
It reports $F=0$ if all these coefficients vanish, and otherwise it returns one of these coordinates as witness.

In particular, let $\eta,\gamma>0$ be fixed, and suppose that $h\le(1-\eta)d$, $\Delta\ge\gamma d$, $s=o(d)$ and $\max_i\abs{P_i}=o(d)$.
Then the cost is at most $(N+2)^{o(d)}\,\poly(d)\,m^{(1-\min(\eta,\gamma)/2)d}$ for all sufficiently large $d$.
\end{theorem}

The sets $S_a$ may be supplied with the input.
If they are not, one takes for $S_a$ the set of all $i$ with $D_a(P_i)\ge b_i$, which is computed from the partitions.
A smaller set that still satisfies \eqref{eq:PH2:cumulative-hyp}, for instance the scopes with the largest thresholds, taken until their sum reaches $\Delta$, gives a smaller $q$.
The input is not assumed to have any set of groups at which all terms have small rank exponent.
In the regime of the last paragraph of the theorem no single scope can supply a deficit that is linear in $d$, because the scopes themselves have $o(d)$ groups, and still the term exponent is sublinear and a fixed fraction of the exponent of $m$ is saved.

The proof builds, for every used scope, one space of tables that contains the short lists of all terms that use the scope, and takes pivots for it.
For a term $a$ the product of the interpolation projections of the scopes in $S_a$ fixes $H_a$.
These products commute, so by \cref{app:PH2:annihilator} it is enough to know that each of them annihilates $F$.
This is a statement about the coefficients of $F$ on a product of pivot cylinders, and this set is small because the pivot sets are small.

\begin{proof}
Step 1: lists and pivots.
Let $P_i$ be a used scope, and let $\Lambda_i$ be the union of the short lists at $P_i$ of all terms $H_a$ with $i\in S_a$, as in \cref{app:PH2:short-list} with $U=[d]$.
Such a term contributes $m^{w_a(P_i)}=m^{\abs{P_i}-D_a(P_i)}\le m^{\abs{P_i}-b_i}$ tables, so $\Lambda_i$ has at most
\[
L_i=N\,m^{\abs{P_i}-b_i}
\]
members.
Writing them out costs $O(Nd\,m^{2\abs{P_i}-b_i})$ operations by \cref{app:PH2:short-list}(iii).
We apply \cref{app:PH2:interp} to $\Lambda_i$ in $V_{P_i}=k^{[m]^{P_i}}$.
It gives a set of pivots $I_i\subseteq[m]^{P_i}$ with $\abs{I_i}\le L_i$ and the interpolation basis $(\ell_{i,v})_{v\in I_i}$ of the span of $\Lambda_i$, at a cost of $O(m^{\abs{P_i}}L_i^{2})=O(N^{2}m^{3\abs{P_i}-2b_i})$ operations.
Since $b_i\le\abs{P_i}$, the cost of writing out the list is within the same bound.
Let $Q_i$ be the interpolation projection at these pivots, extended to $V_{[d]}$.

Step 2: the projections fix their terms and commute.
The maps $Q_i$ act on pairwise disjoint sets of groups, so they commute.
For a set $S$ of used scopes put $Q_S=\prod_{i\in S}Q_i$.
If $i\in S_a$, the expansion \eqref{eq:PH2:expansion} of $H_a$ at $P_i$ shows that $H_a$ lies in the product of the span of $\Lambda_i$ with $V_{P_i^c}$, and therefore $Q_iH_a=H_a$.
Hence $Q_{S_a}H_a=H_a$ for every term $a$.
The maps $Q_{S_a}$ commute with each other.
By \cref{app:PH2:annihilator}, if $Q_{S_a}F=0$ for every $a$, then $F=0$.

Step 3: cylinders.
Applying \eqref{eq:PH2:Q-on-T} once for each $i\in S$ gives, for every tensor $T$ on $[d]$,
\begin{equation}\label{eq:PH2:QS-on-T}
Q_ST=\sum_{(v_i)_{i\in S}}\ \bigotimes_{i\in S}\ell_{i,v_i}\otimes T\bigl((v_i)_{i\in S},\cdot\bigr),
\end{equation}
where $v_i$ runs over $I_i$ and the last factor is the slice of $T$ at the labels $v_i$ on the scopes $P_i$.
So $Q_ST=0$ as soon as $T$ vanishes on the set
\[
\mathcal Z_S=\{u\in[m]^{d}:\ u_{P_i}\in I_i\text{ for all }i\in S\},
\]
which we call the pivot cylinder of $S$.
The test goes through the distinct sets among $S_1,\dots,S_N$.
For each such set $S$ it evaluates $F[u]$ at every $u\in\mathcal Z_S$ from the supplied product formula, with $O(Nd)$ operations for one coordinate.
If it finds a nonzero value it returns $u$.
If it finds none, then $Q_{S_a}F=0$ for every $a$ and $F=0$ by Step~2.
Conversely, if $F=0$ no nonzero value is found.
The maps $Q_i$ and $Q_S$ occur only in this argument, and no projection is ever computed.

Step 4: the cost.
For $S=S_a$ we have
\[
\abs{\mathcal Z_S}=\prod_{i\in S}\abs{I_i}\cdot m^{d-\sum_{i\in S}\abs{P_i}}
\le N^{\abs S}\,m^{d-\sum_{i\in S}b_i}\le(N+1)^{q}\,m^{d-\Delta},
\]
by $\abs{I_i}\le Nm^{\abs{P_i}-b_i}$ and \eqref{eq:PH2:cumulative-hyp}.
There are at most $N$ distinct sets, so the evaluations cost $O(N^{2}d)\,(N+1)^{q}m^{d-\Delta}$ operations.
Step~1 is carried out for at most $s\le d$ scopes, and the input is read once.
This gives \eqref{eq:PH2:cumulative-cost}.

In the regime of the last paragraph we have $q\le s=o(d)$, so $(N+1)^{q}\le(N+2)^{o(d)}$.
Moreover $m^{h}\le m^{(1-\eta)d}$ and $m^{d-\Delta}\le m^{(1-\gamma)d}$, and the middle sum is at most $d\,m^{3\max_i\abs{P_i}}=d\,m^{o(d)}$.
For large $d$ all three terms are below $m^{(1-\min(\eta,\gamma)/2)d}$.
\end{proof}

Apart from the one reading of the input, the test of \cref{app:PH2:cumulative} uses the factor tables only through lookups of single entries, in the short lists and in the evaluation of coefficients.
We use this in \cref{app:PH2:conditioned}.

The case in which every term uses one scope, with a deficit that is linear in $d$, has a constant term exponent.

\begin{corollary}\label{app:PH2:single}
Let $F$ be as in \cref{app:PH2:cumulative}, over an arbitrary field, and let $\gamma>0$.
Let $P_1,\dots,P_s\subseteq[d]$ be pairwise disjoint nonempty sets with $\abs{P_j}\le d/3$, and suppose that every term $a$ has an index $j$ with
\[
D_a(P_j)\ge\gamma d .
\]
Then there is a deterministic zero test with witness of cost
\begin{equation}\label{eq:PH2:single-cost}
\poly(N,d)\,m^{\max\{h,\,(1-\gamma)d\}}
\end{equation}
operations, where the exponents of $N$ and $d$ are absolute constants.
In particular the term exponent is a constant.
The witness is a coordinate on the pivot cylinder of one of the scopes.
The scopes need not cover $[d]$.
\end{corollary}

\begin{proof}
For every term choose one index $j(a)$ with $D_a(P_{j(a)})\ge\gamma d$, which is found from the partitions, and discard the scopes that are not chosen by any term.
Deficits are integers, so $D_a(P_{j(a)})\ge\ceil{\gamma d}$.
A chosen scope satisfies $\abs{P_j}\ge D_a(P_j)\ge\ceil{\gamma d}$ for a term that chose it.
So \cref{app:PH2:cumulative} applies with $b_j=\ceil{\gamma d}$ for all $j$, with $S_a=\{j(a)\}$, with $q=1$ and with $\Delta=\ceil{\gamma d}$.
Since $\abs{P_j}\le d/3$ we have $3\abs{P_j}-2b_j\le(1-2\gamma)d$, and there are at most $d$ scopes.
The bound \eqref{eq:PH2:cumulative-cost} becomes $\poly(N,d)\bigl(m^{h}+m^{(1-2\gamma)d}+m^{(1-\gamma)d}\bigr)$, which is \eqref{eq:PH2:single-cost}.
\end{proof}

\begin{remark}\label{app:PH2:rem-search}
We add three comments on the hypotheses of \cref{app:PH2:cumulative,app:PH2:single}.

Firstly, suppose that the scopes of \cref{app:PH2:single} are not supplied, and that it is only known that a family of at most $s_0$ scopes with the stated property may exist.
One then searches for it.
A family of at most $s_0$ pairwise disjoint sets is a colouring of the $d$ groups with $s_0+1$ colours, where one colour marks the groups outside all sets.
For each of the $(s_0+1)^{d}$ colourings the sizes of the sets and the deficits of all terms are computed in time polynomial in $N$ and $d$.
So the search finds a family or shows that none exists at an additional cost of $(s_0+1)^{d}\,\poly(N,d)$.
For fixed $s_0$ and for all $m$ with $m^{1-\gamma}\ge s_0+1$ this is within \eqref{eq:PH2:single-cost}.

Secondly, the proof of \cref{app:PH2:cumulative} does not use the hypothesis $\abs{P_i}\le d/3$.
With the elimination of \cref{app:PH2:interp}, a scope of any size whose assigned terms have deficit at least $b_i$ contributes the term $m^{3\abs{P_i}-2b_i}$ to \eqref{eq:PH2:cumulative-cost}.
The hypothesis only ensures that this exponent is at most $d-2b_i$.

Thirdly, the exponent $3\abs{P_i}-2b_i$ can be lowered with fast matrix multiplication.
Let $\omega_0=\log_27$ as in \cref{src:12.1}.
Apply \cref{src:12.1} over the field $k$ to the matrix whose rows are the $L_i$ members of the list $\Lambda_i$, each a vector of length $m^{\abs{P_i}}$.
It selects members that form a basis of the span.
Apply it a second time to the matrix $G$ that has these basis members as its columns.
It selects independent rows $I$ of $G$ and returns a matrix $C$ with $G=C\,G[I,{:}]$.
The columns of $G$ are independent, so $G[I,{:}]$ is an invertible square matrix and $C=G\,G[I,{:}]^{-1}$.
Hence the columns of $C$ lie in the span of the list, and the rows of $C$ in $I$ form an identity matrix: the columns of $C$ are the interpolation basis at the pivots $I$.
The two applications cost $O\bigl((m^{\abs{P_i}}+L_i)L_i^{\omega_0-1}\bigr)$ operations up to a factor polynomial in $d\log m$.
With $L_i\le Nm^{\abs{P_i}-b_i}$ and $b_i\ge0$ this is at most $\poly(N,d,\log m)\,m^{\omega_0\abs{P_i}-(\omega_0-1)b_i}$.
So the disjoint covers also apply to somewhat larger scopes.
The proof of the test is unchanged, and \cref{app:PH2:cumulative,app:PH2:single} as stated need no fast matrix multiplication.
\end{remark}

The next example shows that \cref{app:PH2:single} reaches families with exponentially many cuts that cross each other.

\begin{example}\label{app:PH2:ex-balanced}
Let $d$ be a multiple of twelve, and fix a partition of $[d]$ into three sets $P_1,P_2,P_3$ of size $d/3$.
We admit every cut $B\mid B^c$ of the groups with $\abs B=d/2$ for which one of the two sides contains one of the three sets entirely.
The other groups may be distributed over the two sides in any way.
The sides that contain $P_1$ alone give $\binom{2d/3}{d/6}$ distinct cuts, since such a side is $P_1$ together with $d/6$ of the remaining $2d/3$ groups.
The cuts of this family need not be compatible with each other, and they need not be close to one common cut in symmetric difference.

Let $F$ be a sum of $N$ products, each along a cut of the family.
If a side $B$ of the cut of a term contains $P_j$, then the block $B$ contributes $2\abs{P_j}-\abs B=2d/3-d/2=d/6$ to the deficit at $P_j$, and the other side is disjoint from $P_j$.
So every term has deficit $d/6$ at one of the three scopes, and \cref{app:PH2:single} with $\gamma=1/6$ and $h=d/2$ gives a zero test with witness of cost
\[
\poly(N,d)\,m^{5d/6}
\]
over every field.
The number of distinct cuts enters only through the number $N$ of supplied products.
In this example the lists and the elimination cost $\poly(N,d)\,m^{2d/3}$, and reading the factors costs $\poly(N,d)\,m^{d/2}$.
The exponent $5d/6$ comes from the three pivot cylinders.
\end{example}

The family of \cref{app:PH2:ex-balanced} cannot be handled through the deficits at one common scope, as long as the scope has at most $5d/12$ groups.

\begin{proposition}\label{app:PH2:no-prefix}
Let $d$, $P_1,P_2,P_3$ and the family of cuts be as in \cref{app:PH2:ex-balanced}.
For every set $P\subseteq[d]$ with $\abs P\le5d/12$ there is a cut $B\mid B^c$ of the family such that
\[
\abs{B\cap P}\le d/4\qquad\text{and}\qquad\abs{B^c\cap P}\le d/4 .
\]
For this cut the deficit \eqref{eq:PH2:deficit} at $P$ is zero.
\end{proposition}

\begin{proof}
The three sets $P_j$ partition $[d]$, so one of them satisfies $c\le\abs P/3$, where $c=\abs{P\cap P_j}$.
We look for a cut with the side $B=P_j\cup R$, where $R$ consists of $d/6$ groups outside $P_j$, and we let $t=\abs{P\cap R}$.
Outside $P_j$ there are $\abs P-c$ groups of $P$ and $2d/3-(\abs P-c)$ groups that are not in $P$.
The second number is at least $2d/3-5d/12=d/4\ge d/6$.
So for every integer $t$ with $0\le t\le\min\{d/6,\abs P-c\}$ there is a set $R$ with $\abs{P\cap R}=t$.

For this cut $\abs{B\cap P}=c+t$ and $\abs{B^c\cap P}=\abs P-c-t$.
Both are at most $d/4$ if and only if
\[
\abs P-d/4\le c+t\le d/4 .
\]
The available values of $c+t$ are the integers from $c$ to $c+\min\{d/6,\abs P-c\}$, and the required values are the integers from $\abs P-d/4$ to $d/4$; all four bounds are integers because $12$ divides $d$.
The second interval is not empty, since $\abs P\le d/2$.
Its upper end is not below the lower end of the first, because $c\le\abs P/3\le5d/36<d/4$.
The upper end of the first interval is not below the lower end of the second.
Indeed, if $\abs P-c\le d/6$ this upper end is $\abs P\ge\abs P-d/4$, and otherwise it is $c+d/6\ge d/6\ge\abs P-d/4$, where the last inequality is $\abs P\le5d/12$.
Two intervals of integers with these properties have a common element, and it gives the cut.

The two blocks of this cut have size $d/2$ and meet $P$ in at most $d/4$ groups each, so both terms $\max\{0,2\abs{B\cap P}-\abs B\}$ of the deficit vanish.
\end{proof}

\Cref{app:PH2:no-prefix} is a statement about the deficit function \eqref{eq:PH2:deficit}.
It says that no test for this family can rest on one set of at most $5d/12$ groups at which every cut has a positive deficit.
This includes a common prefix of at most $5d/12$ groups, as used by the methods of the first row of \cref{tab:S15a:regimes}, and in particular a prefix of $d/\log_27$ groups, since $d/\log_27<5d/12$.
It is not a lower bound for other algorithms, and it says nothing about fractional cuts or about the ranks of particular factors.
The saving of \cref{app:PH2:ex-balanced} comes from projections on different scopes for different terms.

The second example uses the cumulative form.
No scope has a linear number of groups, and the saving is collected from about $\sqrt d$ scopes.

\begin{example}\label{app:PH2:ex-sqrt}
Let $s=\ceil{\sqrt d}$ and partition $[d]$ into sets $P_1,\dots,P_s$ of sizes $\floor{d/s}$ or $\ceil{d/s}$.
Fix $0<\rho<1$ and $0<\eta<1$.
We admit every partition $\pi_a$ with blocks of size at most $h\le(1-\eta)d$ in which the blocks that lie inside one of the sets $P_i$ cover at least $\rho d$ groups.
The other blocks may cross the sets $P_i$ in any way, and the number of distinct partitions is not restricted.

A block of size $j$ inside $P_i$ contributes $j$ to $D_a(P_i)$, so $\sum_iD_a(P_i)\ge\rho d$.
Let $b_i=b=\floor{\rho d/(2s)}$ for all $i$, and let $S_a$ be the set of all $i$ with $D_a(P_i)\ge b$.
For large $d$ we have $1\le b\le\abs{P_i}\le d/3$.
The scopes outside $S_a$ have total deficit less than $sb\le\rho d/2$, so the scopes in $S_a$ have total deficit more than $\rho d/2$.
A deficit at $P_i$ is at most $\abs{P_i}\le\ceil{d/s}\le2d/s$.
Hence $\abs{S_a}\ge(\rho d/2)/(2d/s)=\rho s/4$, and for large $d$
\[
\sum_{i\in S_a}b_i\ge\frac{\rho s}{4}\cdot\frac{\rho d}{3s}=\frac{\rho^{2}d}{12},
\]
where we used $b\ge\rho d/(3s)$.
\Cref{app:PH2:cumulative} with $\Delta=\ceil{\rho^{2}d/12}$ and $q\le s$ gives, for large $d$, a zero test with witness of cost
\[
(N+1)^{O(\sqrt d)}\,\poly(d)\,m^{(1-\epsilon)d},\qquad\epsilon=\min(\eta,\rho^{2}/24)>0 .
\]
Here the middle sum of \eqref{eq:PH2:cumulative-cost} is at most $s\,m^{3\ceil{d/s}}=m^{O(\sqrt d)}$.
The same holds for any other number of scopes that tends to infinity and is $o(d)$, with scopes of size $o(d)$, and the term exponent is then sublinear accordingly.
The example is a promise on the distribution of the blocks that lie inside scopes.
It does not cover every partition with a bounded maximal block.
\end{example}

\begin{remark}\label{app:PH2:limits-disjoint}
Disjoint covers do not exist for arbitrary families of cuts.
Let $d\ge12$ be even and consider the family of all cuts $B\mid B^c$ with $\abs B=d/2$.
Let $P_1,\dots,P_s$ be pairwise disjoint sets with $\abs{P_j}\le d/3$.
Put $\floor{\abs{P_j}/2}$ groups of each $P_j$ on the side $B$ and as many on the side $B^c$.
The groups that are left are one group from each $P_j$ of odd size and the groups outside all the $P_j$.
We distribute them over the two sides so that both sides have $d/2$ groups, which is possible because the two sides have received equally many groups so far.
Each side then meets each $P_j$ in at most $\ceil{\abs{P_j}/2}\le d/6+1/2\le d/4$ groups, so the deficit of this cut is zero at every $P_j$.
Thus the hypotheses of \cref{app:PH2:cumulative,app:PH2:single} fail for this family, whatever the scopes and the thresholds are.

To cover such a family one would have to use compression scopes that overlap.
Interpolation projections of overlapping scopes do not commute in general, and then \cref{app:PH2:annihilator} is not available.
The rest of \cref{app:PH2:scopes} treats three situations in which overlaps can be handled: a common overlap set that is fixed in advance, nested scopes, and nested scopes with guard groups.
\end{remark}

\paragraph{A conditioned overlap set.}
Suppose that the proposed scopes $P_1,\dots,P_s$ overlap, and that there is a set $E$ of groups such that the sets $P_i\setminus E$ are pairwise disjoint.
The labels on $E$ are fixed in all $m^{\abs E}$ ways, and every slice of $F$ is tested with the scopes $P_i\setminus E$.
The next lemma says how much deficit a scope keeps when $E$ is removed.

\begin{lemma}\label{app:PH2:delete}
Let $\pi$ be a partition of $[d]$, let $P,E\subseteq[d]$, and let $\pi'$ be the partition of $[d]\setminus E$ into the nonempty sets $B\setminus E$ with $B\in\pi$.
Then
\begin{equation}\label{eq:PH2:delete}
D_{\pi'}(P\setminus E)\ \ge\ D_\pi(P)-\abs{P\cap E}.
\end{equation}
\end{lemma}

\begin{proof}
For a block $B\in\pi$ let $x_B=\abs{B\cap P}-\abs{B\setminus P}$, so that $B$ contributes $\max\{0,x_B\}$ to $D_\pi(P)$.
The block $B\setminus E$ of $\pi'$ has the corresponding difference
\[
x'_B=\abs{(B\cap P)\setminus E}-\abs{(B\setminus P)\setminus E}=x_B-\abs{B\cap P\cap E}+\abs{(B\setminus P)\cap E}\ \ge\ x_B-\abs{B\cap P\cap E}.
\]
Hence $\max\{0,x'_B\}\ge\max\{0,x_B\}-\abs{B\cap P\cap E}$; a block with $B\setminus E=\varnothing$ has $x'_B=0$ and satisfies the same inequality.
Summing over the blocks gives \eqref{eq:PH2:delete}, because the sets $B\cap P\cap E$ partition $P\cap E$.
\end{proof}

The loss $\abs{P\cap E}$ in \eqref{eq:PH2:delete} is smaller than what one loses by discarding the groups of $P\cap E$ from the scope without fixing them.
Discarded groups stay in the tensor on the side of the complement, and a group that moves from $P$ to the complement can lower the deficit by two.

\begin{theorem}\label{app:PH2:conditioned}
Let $F$ be as in \cref{app:PH2:cumulative}.
Let $E\subseteq[d]$, put $d'=d-\abs E$, and let $P_1,\dots,P_s\subseteq[d]$ be sets such that the sets $P_i'=P_i\setminus E$ are nonempty, pairwise disjoint and of size $\abs{P_i'}\le d'/3$.
Let $b_1',\dots,b_s'\ge1$ and $\Delta\ge1$ be integers, and for every term $a$ let $S_a\subseteq[s]$ be a set such that
\begin{equation}\label{eq:PH2:conditioned-hyp}
D_a(P_i)\ge b_i'+\abs{P_i\cap E}\quad\text{for all }i\in S_a,\qquad\sum_{i\in S_a}b_i'\ge\Delta .
\end{equation}
Put $q=\max_a\abs{S_a}$.
Then there is a deterministic zero test with witness of cost at most
\begin{equation}\label{eq:PH2:conditioned-cost}
\poly(N,d)\Bigl(m^{h}+\sum_{i\ \mathrm{used}}m^{\abs E+3\abs{P_i'}-2b_i'}+(N+1)^{q}\,m^{d-\Delta}\Bigr)
\end{equation}
operations in $k$.
A witness consists of a label on $E$ and of a coordinate on a pivot cylinder of the slice of $F$ at this label.
\end{theorem}

\begin{proof}
Fix a label $e$ on $E$.
The slice $F(\cdot,e)$ is a tensor on the $d'$ groups of $[d]\setminus E$.
It is the sum of the slices $H_a(\cdot,e)$, and $H_a(\cdot,e)$ is a partition product whose partition $\pi_a'$ consists of the nonempty sets $B\setminus E$ with $B\in\pi_a$.
Its factor on $B\setminus E$ is the slice of $f_{a,B}$ at the labels of $e$ on $B\cap E$, and the blocks inside $E$ give scalars, which we multiply into one of the other factors.
By \cref{app:PH2:delete} and \eqref{eq:PH2:conditioned-hyp}, for $i\in S_a$,
\[
D_{\pi_a'}(P_i')\ \ge\ D_a(P_i)-\abs{P_i\cap E}\ \ge\ b_i' .
\]
A deficit at $P_i'$ is at most $\abs{P_i'}$, so $b_i'\le\abs{P_i'}$ for every used scope.
Thus the slice satisfies the hypotheses of \cref{app:PH2:cumulative} on $d'$ groups, with the scopes $P_i'$, the thresholds $b_i'$, the same sets $S_a$ and the same $\Delta$.
A term whose slice is zero may be kept; it changes nothing in the argument.

We run the test of \cref{app:PH2:cumulative} for each of the $m^{\abs E}$ labels $e$.
The factor tables of a slice are not written out.
Every entry of a table of the slice is an entry of a supplied table, and the test uses the tables only through lookups of entries.
In the short lists a coordinate vector needs no entry at all, and a slice $f_B(\cdot,y)$ needs the entries of the supplied table at the labels given by $y$ and $e$.
So the input is read once, at the cost $O(Nd\,m^{h})$, and all other costs of \eqref{eq:PH2:cumulative-cost}, taken for $d'$ groups, are multiplied by $m^{\abs E}$.
The term $(N+1)^{q}m^{d'-\Delta}$ becomes $(N+1)^{q}m^{d-\Delta}$, and this gives \eqref{eq:PH2:conditioned-cost}.

If the test of a slice returns a witness $u'$, then $F[u',e]\neq0$.
If all slices are reported to be zero, then $F=0$.
\end{proof}

Two regimes of \cref{app:PH2:conditioned} deserve mention.
Firstly, let $\zeta,\gamma,\eta>0$ be fixed and suppose that $\abs E\le(1-\zeta)d$, $h\le(1-\eta)d$, $\Delta\ge\gamma d$, $q=o(d)$ and $\max_i\abs{P_i'}=o(d)$.
Then the cost is $(N+2)^{o(d)}\,\poly(d)\,m^{(1-\epsilon)d}$ for a fixed $\epsilon>0$ and all large $d$.
Secondly, if every chosen threshold satisfies $b_i'\ge\gamma d$, each term needs one scope only, as in \cref{app:PH2:single}, because $\abs E+3\abs{P_i'}-2b_i'\le d-2\gamma d$.
The set $E$ may be larger than the deficit of any single scope.
What the hypothesis \eqref{eq:PH2:conditioned-hyp} limits is the intersection of $E$ with the scopes that a term uses.
The theorem does not help for the family of all balanced cuts of \cref{app:PH2:limits-disjoint}: conditioning removes overlaps, but it does not create a deficit where the unconditioned scopes have none.

\paragraph{Integer inputs and a composite modulus.}
We turn to inputs with integer entries and to an arbitrary modulus $M\ge2$, which is given in binary and is not factored.
The entries may be given by scalar DAGs, as in \cref{sec:src:8}.
The aim is that of \cref{src:8.1}(ii) and of \cref{src:9.4}.
We want to decide whether all coefficients of $F$ are divisible by $M$, to return a coordinate at which this fails, and otherwise to build a coefficient circuit for the quotient $F/M$, that is, a division-free integer circuit for the polynomial $\sum_u(F[u]/M)\prod_{i}x_{i,u_i}$.
Under the hypotheses of \cref{app:PH2:cumulative} this can be done with the same exponents of $m$, and the number of terms enters with the exponent $O(s+1)$.
In \cref{tab:S15a:regimes} this combination of a test modulo a composite modulus with the construction of the exact integer quotient is called constructive saturation for composite moduli.

Two parts of the argument for fields have to be replaced.
Firstly, over $\Z/M\Z$ the span of a list of tables need not have a basis.
For a prime $p$ the vectors $(p,0)$ and $(0,p)$ vanish modulo $p$, but modulo $p^{2}$ they are nonzero, and a free submodule of $(\Z/p^{2}\Z)^{2}$ that contains both has rank two.
So a basis that is computed modulo $p$ and then lifted would be wrong.
\Cref{app:PH2:cover} replaces the span by a free direct summand that contains the list.
It finds pivots for this summand after $M$ has been split into pairwise coprime factors.
The factors are found by gcd computations, and they are not prime in general.
Secondly, the test does not produce the quotient.
The quotient is assembled from an exact decomposition of the identity map into products of the projections and of their complements, in which every piece is divisible by the modulus for a visible reason.

\begin{lemma}\label{app:PH2:cover}
Let $M\ge2$ be an integer and let $g_1,\dots,g_L$ be vectors in $(\Z/M\Z)^{t}$.
The following objects are computed deterministically and without a factorization of $M$, in $O(tL^{2})\,\poly(\log(2M))$ bit operations.
\begin{enumerate}[label=(\roman*)]
\item A number $r\le\min\{t,L\}$ and vectors $c_1,\dots,c_r$ that are part of a basis of the free module $(\Z/M\Z)^{t}$ and whose span contains $g_1,\dots,g_L$.
\item One of the following two outputs.
The first output is a set $I\subseteq[t]$ of $r$ indices together with vectors $\ell_v\in(\Z/M\Z)^{t}$, for $v\in I$, that form a basis of the span of $c_1,\dots,c_r$ and satisfy $\ell_v[v']=1$ for $v=v'$ and $\ell_v[v']=0$ for distinct $v,v'\in I$.
In this case $g_j=\sum_{v\in I}g_j[v]\,\ell_v$ for every $j$.
The second output is a pair of coprime integers $M',M''\ge2$ with $M'M''=M$.
\item Pairwise coprime integers $n_1,\dots,n_\tau\ge2$ with $n_1\cdots n_\tau=M$ such that the first output of (ii) is obtained for the list reduced modulo $n_j$, for every $j$.
For finitely many lists, possibly of vectors of different lengths, these integers can be chosen common to all lists, and the cost is then at most $O(\log M)$ times the sum of the costs for the single lists.
\end{enumerate}
\end{lemma}

We call the span of $c_1,\dots,c_r$ a free cover of the list, the integers $n_j$ the components of $M$, and the set $I$ of the first output of (ii) a set of pivots of the cover.
Since the $n_j$ are pairwise coprime and at least $2$, their number $\tau$ is at most $\log_2M$.

\begin{proof}
(i) We write the vectors as the columns of a matrix $X$ with $t$ rows and $L$ columns, with entries represented in $[0,M)$, and bring $X$ to diagonal form by operations on the rows and on the columns that are invertible over $\Z/M\Z$.
For rows there are three kinds of operation.
The first exchanges two rows.
The second subtracts a multiple of one row from another row.
The third is defined for integers $a,b$, not both zero, with $c=\gcd(a,b)$ and integers $\mu,\mu'$ with $\mu a+\mu'b=c$: it replaces two rows $\rho,\rho'$ by
\[
\mu\rho+\mu'\rho'\qquad\text{and}\qquad-(b/c)\,\rho+(a/c)\,\rho' .
\]
Its determinant is $\mu(a/c)+\mu'(b/c)=1$.
If the two rows have the entries $a$ and $b$ in some column, the new rows have the entries $c$ and $0$ in this column.
The same three kinds are used for columns.

The diagonal positions $(j,j)$, $j=1,2,\dots$, are treated in turn.
When the position $j$ is reached, the rows and the columns of index below $j$ are zero outside the diagonal.
We call the entries in the rows and columns of index at least $j$ the remaining part.
If the remaining part is zero, the procedure stops with $r=j-1$.
Otherwise exchanges of rows and of columns bring a nonzero entry to the position $(j,j)$.
The position is then treated in passes.
At the beginning of a pass let $a\in[1,M)$ be the entry at $(j,j)$ and let $g=\gcd(a,M)$, so that $g<M$.
\begin{enumerate}[label=(\alph*)]
\item Suppose that column $j$ has an entry $b$ in a row $i>j$ that is not divisible by $g$.
We apply the third operation with $(a,b)$ to the rows $j$ and $i$.
If row $j$ has such an entry in a column $i>j$, we do the same with the columns $j$ and $i$.
The entry at $(j,j)$ becomes $\gcd(a,b)$, and its greatest common divisor with $M$ is $\gcd(a,b,M)=\gcd(g,b)$, which is a proper divisor of $g$.
The pass ends.
\item Otherwise all entries of row $j$ and of column $j$ in the remaining part are divisible by $g$.
For an entry $b$ at $(i,j)$ with $i>j$, let $\kappa$ be an integer with $\kappa\equiv(b/g)(a/g)^{-1}\pmod{M/g}$; the inverse exists because $a/g$ is prime to $M/g$.
Then $\kappa a\equiv b\pmod M$, and subtracting $\kappa$ times row $j$ from row $i$ makes the entry at $(i,j)$ zero.
In this way column $j$ is cleared below the diagonal, and then row $j$ is cleared to the right of the diagonal by operations on columns.
\item After (b), suppose that some entry $b$ at a position $(i,i')$ with $i,i'>j$ is not divisible by $g$.
We add row $i$ to row $j$.
The entry at $(j,j)$ does not change, because the entry at $(i,j)$ is zero, and the entry at $(j,i')$ becomes $b$.
We apply the third operation with $(a,b)$ to the columns $j$ and $i'$.
As in (a), the greatest common divisor of the entry at $(j,j)$ with $M$ becomes a proper divisor of $g$, and the pass ends.
\item If there is no such entry, the position $j$ is finished.
\end{enumerate}
A pass that does not finish the position replaces $g$ by a proper divisor, so at most $\log_2M$ such passes occur at one position.
The operations at position $j$ combine rows of index at least $j$, which vanish in the columns of index below $j$, and columns of index at least $j$, which vanish in the rows of index below $j$.
So the rows and columns that were finished earlier stay as they are, and after (d) row $j$ and column $j$ are zero outside the diagonal.
A pass consists of at most $t$ operations on rows and at most $L$ operations on columns, of a scan of the remaining part, and of gcd and inverse computations on integers below $M$.
This is $O(tL)$ operations modulo $M$.
There are at most $\min\{t,L\}$ positions, so the diagonalization costs $O(tL\min\{t,L\}\log M)$ such operations.
The test in (c) is not needed for what follows; with it the diagonal entries divide each other in order.

Let $U$ be the product of the operations on rows and $V$ the product of the operations on columns, so that $UXV$ is zero outside the positions $(i,i)$ with $i\le r$.
The columns of $XV=U^{-1}(UXV)$ are multiples of the vectors $c_i=U^{-1}e_i$ with $i\le r$, and the columns of $X$ are combinations of the columns of $XV$ because $V$ is invertible.
The vectors $U^{-1}e_1,\dots,U^{-1}e_t$ form a basis of $(\Z/M\Z)^{t}$.
This proves (i), with $r\le\min\{t,L\}$.
To compute $c_1,\dots,c_r$ we keep the list of the operations on rows and apply their inverses, in the reverse order, to $e_1,\dots,e_r$.
An operation on rows involves two rows, so its inverse changes at most two entries of a vector.
There are $O(t\min\{t,L\}\log M)$ operations on rows and $r\le L$ vectors, which is within the stated bound.
No matrix with $t$ rows and $t$ columns is formed.

(ii) Let $C$ be the matrix with the columns $c_1,\dots,c_r$.
For every prime $p$ that divides $M$ the columns of $C$ are linearly independent modulo $p$, because they are columns of a matrix that is invertible modulo $M$.
Operations on the columns that are invertible modulo $M$ keep this property, and they do not change the span of the columns.

A normalization attempt has $r$ steps.
Before step $j$, rows $v_1,\dots,v_{j-1}$ have been selected, each column of index $i<j$ has the entry $1$ in row $v_i$ and the entry $0$ in the other selected rows, and the columns of index at least $j$ vanish in all selected rows.
In step $j$ we look for an entry, in a row that is not selected and in a column of index at least $j$, that is a unit modulo $M$.
Suppose that such an entry is found, in row $v$ and column $i$.
We exchange the columns $i$ and $j$, divide column $j$ by this entry, subtract multiples of column $j$ from all other columns so that row $v$ becomes zero outside column $j$, and put $v_j=v$.
Column $j$ vanishes in the rows selected before, so these rows do not change, and the invariant holds for the next step.
If all $r$ steps succeed, we put $I=\{v_1,\dots,v_r\}$ and let $\ell_{v_i}$ be the column of index $i$.
These vectors have the properties of the first output.
The formula for $g_j$ holds because $g_j$ lies in the span of the $\ell_v$, and the coefficients of a combination of the $\ell_v$ are its entries at the pivots.

Suppose that step $j$ finds no unit.
For an entry $b\in[0,M)$ of column $j$ in a row that is not selected let
\[
g=\gcd(b,M),\qquad M'=\gcd\bigl(M,\ g^{\lambda}\bmod M\bigr),\qquad\lambda=\ceil{\log_2(2M)},
\]
with the convention $\gcd(0,M)=M$.
We have $g>1$, because $b$ is not a unit.
A prime power $p^{e}$ that divides $M$ satisfies $e\le\log_2M\le\lambda$.
Hence $g^{\lambda}$ is divisible by the full power in $M$ of every prime of $M$ that divides $g$, and by no other prime of $M$.
So $M'$ is the product of the full prime powers of $M$ at the primes that divide $b$.
It follows that $M'>1$ and that $M'$ and $M/M'$ are coprime.
Column $j$ is not zero modulo any prime $p$ of $M$, and it vanishes in the selected rows.
So for a prime $p$ of $M$ it has an entry $b$ in a row that is not selected with $p\nmid b$, and for this entry $p\nmid M'$, hence $M'<M$.
The attempt computes $M'$ for the entries of column $j$ until it finds one with $M'<M$, and it stops with the second output, $M'$ and $M''=M/M'$.
The factorization is certified by greatest common divisors, and no prime factor of $M$ is ever identified.
An attempt uses $O(tr^{2})$ operations modulo $M$ and $O(tr^{2})$ computations of a gcd or of a number $M'$, each of bit cost $\poly(\log(2M))$.

(iii) Let $n\ge2$ be a divisor of $M$.
Reduced modulo $n$, the vectors $c_1,\dots,c_r$ are part of a basis of $(\Z/n\Z)^{t}$ and their span contains the reduced list.
So (ii) can be applied modulo $n$ with the reduced cover.
We apply (ii) modulo $M$.
Whenever an application returns two factors, we apply (ii) modulo both of them.
The moduli at which the first output is obtained are pairwise coprime, they are at least $2$, and their product is $M$.
These are the components $n_1,\dots,n_\tau$.
The applications form a binary tree with $\tau\le\log_2M$ leaves, so there are fewer than $2\log_2M$ of them, and with $r\le L$ the total cost is within the stated bound.

For several lists we compute the free cover of each list by (i).
An application modulo $n$ now treats the lists one after the other, and it stops with a factorization of $n$ as soon as the attempt for one list does.
Both factors are then tried with all lists.
The tree of applications is bounded as before, and the components at its leaves are common to all lists.
\end{proof}

If $M$ is a power of a prime $p$, the second output of (ii) does not occur: a residue is a unit unless $p$ divides it, and a column that is nonzero modulo $p$ has a unit entry.
An example with a factorization is the vector $(2,3)$ modulo $6$.
It is part of a basis of $(\Z/6\Z)^{2}$ and has no unit entry.
The entry $2$ gives $M'=\gcd(6,2^{4}\bmod6)=2$, and the vector has the unit entry $3$ modulo $2$ and the unit entry $2$ modulo $3$.
A component need not be a prime power, and modulo a component the free cover may have larger rank than the list requires.
The algorithm below only uses that the rank is at most the length of the list.

\begin{theorem}\label{app:PH2:composite}
Let $F=\sum_{a=1}^{N}H_a$ be a sum of partition products on $d$ groups of alphabet $[m]$ whose factor entries are integers given by scalar DAGs, with all blocks of size at most $h$.
Let the scopes $P_1,\dots,P_s$, the thresholds $b_1,\dots,b_s$, the integer $\Delta\ge1$ and the sets $S_a$ be as in \cref{app:PH2:cumulative}, with \eqref{eq:PH2:cumulative-hyp}, and suppose that every scope is used.
Let $M\ge2$ be an integer given in binary.
There is a deterministic algorithm, which does not factor $M$, that either returns a coordinate $u$ with $F[u]\not\equiv0\pmod M$ or constructs a coefficient circuit for the quotient $F/M$.
Its cost is at most
\begin{equation}\label{eq:PH2:composite-cost}
(N+2)^{O(s+1)}\,\poly(d,\log(2M))\Bigl(m^{h}+\sum_{i=1}^{s}m^{3\abs{P_i}-2b_i}+m^{d-\Delta}\Bigr).
\end{equation}
The cost counts operations on integers of $O(\log M)$ bits and gates of newly constructed scalar DAGs and circuits, in addition to one reading of the supplied scalar DAGs and of their binary leaves.
No bound on the expanded heights of the input is needed.
\end{theorem}

The output is an ordinary division-free circuit over the integers.
It contains no modular gate and no division gate.
The construction works modulo $M$ directly, and it does not lift a test modulo a prime digit by digit.
The decision and the witness alone are obtained by Steps~1 to~4 of the proof below, at the cost
\[
\poly(N,d,\log(2M))\Bigl(m^{h}+\sum_{i}m^{3\abs{P_i}-2b_i}+(N+1)^{q}\,m^{d-\Delta}\Bigr),\qquad q=\max_a\abs{S_a} ,
\]
as in \cref{app:PH2:cumulative}; the larger factor $(N+2)^{O(s+1)}$ in \eqref{eq:PH2:composite-cost} pays for the quotient.
We note three regimes.
If $s=o(d)$, $\max_i\abs{P_i}=o(d)$, $h\le(1-\eta)d$ and $\Delta\ge\gamma d$ for fixed $\eta,\gamma>0$, the cost \eqref{eq:PH2:composite-cost} is $(N+2)^{o(d)}\poly(d,\log(2M))\,m^{(1-\epsilon)d}$ for a fixed $\epsilon>0$.
In the situation of \cref{app:PH2:single} every used scope has at least $\gamma d$ groups, so at most $1/\gamma$ scopes are used and the term exponent is a constant.
In particular, sums over the balanced cuts of \cref{app:PH2:ex-balanced} can be divided by an arbitrary $M$ in $\poly(N,d,\log(2M))\,m^{5d/6}$ operations.

The proof has two halves.
The first half repeats the test of \cref{app:PH2:cumulative} modulo each component $n$ of $M$, with projections $Q_i$ that are integer matrices and are idempotent over $\Z$.
The second half writes $F$ as the sum of the tensors $\Omega_JF$, where $\Omega_J$ is the product of the $Q_j$ with $j\in J$ and of the complements $\id-Q_i$ with $i\notin J$.
If $J$ contains one of the sets $S_a$, then $\Omega_JF$ is built from coefficients of $F$ on a pivot cylinder that has been tested, and these are divisible by $n$.
If $J$ contains no $S_a$, then every term $H_a$ meets a factor $\id-Q_i$ with $i\in S_a$, and $(\id-Q_i)H_a$ is divisible by $n$ because $Q_i$ fixes the short list of $H_a$ modulo $n$.
In both cases the division by $n$ is a division of scalars or of local tables.

\begin{proof}
Step 1: scalars.
We apply \cref{src:11.4:lem1} with the modulus $M$ to the supplied scalar DAGs.
For every value $z$ at one of their gates this gives the residue $z\bmod M$ and a node $q_M(z)$ of a new division-free scalar DAG with $z=M\,q_M(z)+(z\bmod M)$.
This is done once and adds a constant number of gates for each supplied gate.
For a divisor $n$ of $M$ we have
\[
z=n\Bigl(\frac Mn\,q_M(z)+\floor{\frac{z\bmod M}{n}}\Bigr)+\bigl((z\bmod M)\bmod n\bigr),
\]
so the residue of $z$ modulo $n$ and a node for its quotient by $n$ are obtained with a constant number of further gates, without another pass through the supplied DAG.
Scalars that the algorithm forms from such values by additions and multiplications receive their residues and quotient nodes modulo $n$ from the recurrences of \cref{src:11.4:lem1}, which are valid for every modulus and for negative integers.
We say that such a scalar is annotated modulo $n$.
If its residue is zero, its quotient node computes the exact quotient by $n$.
All computations modulo $M$ or modulo $n$ below use the residues only.

Step 2: expansions.
For every scope $P_i$ and every term $a$ with $i\in S_a$ we take the expansion \eqref{eq:PH2:expansion} of $H_a$ at $P_i$,
\begin{equation}\label{eq:PH2:composite-expansion}
H_a=\sum_{\iota\in\mathcal I_{a,i}}v_{a,i,\iota}\otimes W_{a,i,\iota},\qquad\abs{\mathcal I_{a,i}}=m^{w_a(P_i)}\le m^{\abs{P_i}-b_i}.
\end{equation}
It is an identity over $\Z$.
Let $\Lambda_i$ be the list of all tables $v_{a,i,\iota}$ with $i\in S_a$.
It has at most $L_i=Nm^{\abs{P_i}-b_i}$ members, and its entries are products of at most $d$ supplied entries.

Step 3: covers, components and projections.
We reduce the lists modulo $M$ and apply \cref{app:PH2:cover}(iii) to the $s$ lists $\Lambda_i$, with $t=m^{\abs{P_i}}$.
This gives components $n_1,\dots,n_\tau$ of $M$ that are common to all scopes and, for each component $n$ and each scope, a set of pivots $I_i\subseteq[m]^{P_i}$ with $\abs{I_i}\le L_i$ and tables $\ell_{i,v}$, $v\in I_i$, modulo $n$, as in the first output of (ii).
The cost is $\poly(N,\log(2M))\sum_im^{3\abs{P_i}-2b_i}$.
We fix a component $n$ until Step~9 and do not show it in the notation.

We lift every entry of $\ell_{i,v}$ to its representative in $[0,n)$.
The lifted tables are integer tables, and they still satisfy $\ell_{i,v}[v']=1$ for $v=v'$ and $\ell_{i,v}[v']=0$ for distinct $v,v'\in I_i$, as equalities of integers.
Let
\[
Q_iz=\sum_{v\in I_i}z[v]\,\ell_{i,v}
\]
for integer tables $z$ on $P_i$.
Then $(Q_iz)[v']=z[v']$ for $v'\in I_i$, hence $Q_i(Q_iz)=Q_iz$: the map $Q_i$ is idempotent over $\Z$, and not only modulo $n$.
Its extension to integer tensors on $[d]$ is given by \eqref{eq:PH2:Q-on-T}.
The maps $Q_1,\dots,Q_s$ act on disjoint sets of groups, so they commute over $\Z$.
By the first output of \cref{app:PH2:cover}(ii) every member $v$ of $\Lambda_i$ satisfies $v\equiv\sum_{v'\in I_i}v[v']\,\ell_{i,v'}=Q_iv$ modulo $n$.
So all entries of $v-Q_iv$ are divisible by $n$, and by \eqref{eq:PH2:composite-expansion}
\begin{equation}\label{eq:PH2:fix-mod-n}
Q_iH_a\equiv H_a\pmod n\qquad\text{for }i\in S_a .
\end{equation}

Step 4: the test modulo $n$.
For $S\subseteq[s]$ let $Q_S=\prod_{i\in S}Q_i$ and let $\mathcal Z_S$ be the pivot cylinder of $S$, as in the proof of \cref{app:PH2:cumulative}.
By \eqref{eq:PH2:fix-mod-n} the map $Q_{S_a}$ fixes $H_a$ modulo $n$.
The maps $Q_{S_a}$ commute, and \cref{app:PH2:annihilator}, applied to the tensors with entries in $\Z/n\Z$, shows that $F\equiv0\pmod n$ as soon as $Q_{S_a}F\equiv0\pmod n$ for every $a$.
By \eqref{eq:PH2:QS-on-T} this holds when $F$ vanishes modulo $n$ on every cylinder $\mathcal Z_{S_a}$.
No property of fields is used here.
The test evaluates the residue of $F[u]$ modulo $n$ at every $u$ in $\mathcal Z_{S_a}$, for the distinct sets $S_a$.
A nonzero residue gives a coordinate with $F[u]\not\equiv0\pmod n$, hence with $F[u]\not\equiv0\pmod M$, and the algorithm returns it.
Otherwise $F\equiv0\pmod n$.
The number of evaluations is at most $N(N+1)^{q}m^{d-\Delta}$, as in the proof of \cref{app:PH2:cumulative}.

From now on we assume that the test modulo $n$ has found no witness, and we build a circuit for $F/n$.

Step 5: a decomposition of the identity.
For $J\subseteq[s]$ let
\begin{equation}\label{eq:PH2:omega}
\Omega_J=Q_J\prod_{i\notin J}(\id-Q_i) .
\end{equation}
Expanding the product $\prod_{i=1}^{s}\bigl(Q_i+(\id-Q_i)\bigr)=\id$ gives $\sum_{J\subseteq[s]}\Omega_J=\id$, and therefore
\begin{equation}\label{eq:PH2:omega-sum}
F=\sum_{J\subseteq[s]}\Omega_JF
\end{equation}
over $\Z$.
We call $J$ covered if it contains $S_a$ for some term $a$, and uncovered otherwise.

Step 6: covered sets.
Let $J$ be covered, and let $Y_J$ be the set of groups outside the scopes $P_j$ with $j\in J$.
By \eqref{eq:PH2:QS-on-T},
\[
Q_JF=\sum_{v}\sum_{w}F[v,w]\ \bigotimes_{j\in J}\ell_{j,v_j}\otimes e_w ,
\]
where $v=(v_j)_{j\in J}$ runs over $\prod_{j\in J}I_j$ and $w$ over the labels on $Y_J$.
All coordinates $(v,w)$ lie in $\mathcal Z_J$, which is contained in $\mathcal Z_{S_a}$ for a term $a$ with $S_a\subseteq J$.
There the test of Step~4 found only residues zero, so every $F[v,w]/n$ is an integer.
A scalar DAG for it is obtained by evaluating the product formula of $F[v,w]$ on scalars annotated modulo $n$, with $O(Nd)$ gates.
Applying the remaining factors of \eqref{eq:PH2:omega} gives
\begin{equation}\label{eq:PH2:covered}
\frac{\Omega_JF}{n}=\sum_{v}\sum_{w}\frac{F[v,w]}{n}\ \bigotimes_{j\in J}\ell_{j,v_j}\otimes\bigotimes_{i\notin J}(\id-Q_i)\,e_{w_{P_i}}\otimes e_{w'} ,
\end{equation}
where $w'$ is the part of $w$ outside all scopes, and
\[
(\id-Q_i)\,e_x=
\begin{cases}
e_x-\ell_{i,x},&x\in I_i,\\
e_x,&x\notin I_i .
\end{cases}
\]
The number of pairs $(v,w)$ is
\[
\prod_{j\in J}\abs{I_j}\cdot m^{d-\sum_{j\in J}\abs{P_j}}\le N^{\abs J}m^{d-\sum_{j\in J}b_j}\le(N+1)^{s}\,m^{d-\Delta},
\]
because $\sum_{j\in J}b_j\ge\sum_{j\in S_a}b_j\ge\Delta$.
Each summand of \eqref{eq:PH2:covered} is a scalar times a product of at most $s+1$ polynomials in disjoint sets of variables: the tables $\ell_{j,v_j}$, the tables $e_x-\ell_{i,x}$ or $e_x$, and a monomial.
The circuits of the tables $\ell_{i,v}$ are built once and shared.
No array of all the differences $e_x-\ell_{i,x}$ is written out.

Step 7: uncovered sets.
Let $J$ be uncovered and let $a$ be a term.
Then $S_a\not\subseteq J$, and we choose $i=i(a,J)\in S_a\setminus J$.
By Step~3 the tables
\[
Y_{a,i,\iota}=\frac{v_{a,i,\iota}-Q_iv_{a,i,\iota}}{n}
\]
on $P_i$ have integer entries, and by \eqref{eq:PH2:composite-expansion}
\[
\frac{(\id-Q_i)H_a}{n}=\sum_{\iota\in\mathcal I_{a,i}}Y_{a,i,\iota}\otimes W_{a,i,\iota}.
\]
The entries of $Y_{a,i,\iota}$ are quotient nodes of scalars annotated modulo $n$.
These tables are computed once for all pairs $(a,i)$ with $i\in S_a$.
The other factors of $\Omega_J$ act on scopes that are disjoint from $P_i$, so they act on the tensors $W_{a,i,\iota}$ only.
Expanding the complements,
\[
Q_J\prod_{j\notin J\cup\{i\}}(\id-Q_j)=\sum_{K\subseteq[s]\setminus(J\cup\{i\})}(-1)^{\abs K}\,Q_{J\cup K},
\]
we get
\begin{equation}\label{eq:PH2:uncovered}
\frac{\Omega_JH_a}{n}=\sum_{K}(-1)^{\abs K}\sum_{\iota\in\mathcal I_{a,i}}\ \sum_{v}\ Y_{a,i,\iota}\otimes\bigotimes_{j\in J\cup K}\ell_{j,v_j}\otimes W_{a,i,\iota}(v,\cdot),
\end{equation}
where $v$ runs over $\prod_{j\in J\cup K}I_j$ and $W_{a,i,\iota}(v,\cdot)$ is the slice of $W_{a,i,\iota}$ at the labels $v_j$ on the scopes $P_j$, by \eqref{eq:PH2:QS-on-T}.
This slice is a partition product on the groups outside $P_i$ and outside the scopes of $J\cup K$, and its factors are slices of the factors of $W_{a,i,\iota}$.
For fixed $a$, $J$ and $K$ the number of products in \eqref{eq:PH2:uncovered} is at most
\begin{equation}\label{eq:PH2:uncovered-count}
m^{\abs{P_i}-b_i}\prod_{j\in J\cup K}\abs{I_j}\le(N+1)^{s}\,m^{\sum_{j=1}^{s}(\abs{P_j}-b_j)}\le(N+1)^{s}\,m^{d-\Delta}.
\end{equation}
The last inequality uses that the scopes are disjoint, so that $\sum_j\abs{P_j}\le d$, and that $\sum_{j=1}^{s}b_j\ge\sum_{j\in S_a}b_j\ge\Delta$.
The bound is in terms of the reduced exponents $\abs{P_j}-b_j$ of all scopes together, and not of the deficit of the one scope $P_i$, which may be small.

Step 8: the slices of the factor tables are shared.
The products of \eqref{eq:PH2:uncovered} contain slices of supplied factor tables, and a table of size up to $m^{h}$ must not be copied for every product.
Consider one factor $f=f_{a,B}$, one scope $i$ and one set $J\cup K$.
In \eqref{eq:PH2:composite-expansion} the factor of $W_{a,i,\iota}$ on $B\setminus P_i$ is a slice $f(c,\cdot)$ at a label $c$ on $B\cap P_i$, or a coordinate vector.
Taking the slice at $v$ fixes in addition the labels on the groups of $B$ that lie in the scopes of $J\cup K$.
A coordinate vector becomes zero or a coordinate vector on fewer groups, which needs no table.
A slice $f(c,\cdot)$ becomes the slice of $f$ at a label on the groups of $B$ in $P_i$ and in the scopes of $J\cup K$.
For fixed $f$, $i$ and $J\cup K$ these slices, over all such labels, have together $m^{\abs B}$ entries, because they are the entries of $f$ sorted by this label.
We build the circuit of each such slice once and refer to it by the label, and not by the term, by $\iota$ or by the whole tuple $v$.
There are at most $Nd$ factors and at most $s2^{s}$ pairs of a scope and a set, so all these circuits have at most $(N+2)^{O(s+1)}\poly(d)\,m^{h}$ gates.
Factors on the empty set are scalars and are treated in the same way.

Step 9: the circuit for $F/n$ and the combination of the components.
By \eqref{eq:PH2:omega-sum}, $F/n$ is the sum of \eqref{eq:PH2:covered} over the covered sets $J$ and of \eqref{eq:PH2:uncovered} over the uncovered sets $J$ and all terms $a$.
Every product in these formulas multiplies polynomials in disjoint sets of variables.
So the sum is a coefficient circuit, it is set-multilinear, and it has no division gate: every division by $n$ was a division of an annotated scalar.

We do this for all components.
If the test of Step~4 rejects for one component, the algorithm returns the witness.
Otherwise we have coefficient circuits $G_j$ for $F/n_j$, $j=1,\dots,\tau$.
The integers $M/n_j$ have greatest common divisor $1$, because the $n_j$ are pairwise coprime.
The extended Euclidean algorithm gives integers $c_j$ with $\sum_jc_j\,(M/n_j)=1$, and then
\[
\sum_{j=1}^{\tau}c_j\,G_j=F\sum_{j=1}^{\tau}\frac{c_j}{n_j}=\frac FM .
\]
The $c_j$ have bit length polynomial in $\log M$, and $\tau\le\log_2M$.

Step 10: the cost.
Step~1 reads the supplied DAGs once.
As in Step~1 of the proof of \cref{app:PH2:cumulative}, Steps~2 and~3 cost
\[
\poly(N,d,\log(2M))\sum_im^{3\abs{P_i}-2b_i}.
\]
Step~4 costs $O(N^{2}d)\,(N+1)^{q}m^{d-\Delta}$ operations for one component.
In Step~6 there are at most $2^{s}$ sets $J$, each with at most $(N+1)^{s}m^{d-\Delta}$ summands of $O(Nd+s)$ gates.
The circuits of the tables $\ell_{i,v}$ have $O(d\,\abs{I_i}\,m^{\abs{P_i}})$ gates, which is at most $O(Nd\,m^{3\abs{P_i}-2b_i})$.
In Step~7 the computation of $Q_iv$ for one member $v$ of $\Lambda_i$ costs $O(m^{\abs{P_i}}\abs{I_i})$ operations on annotated scalars, so all tables $Y_{a,i,\iota}$ cost $O(N^{2}m^{3\abs{P_i}-2b_i})$ for the scope $i$.
There are at most $N$ terms and at most $3^{s}$ pairs of disjoint sets $J$ and $K$, and by \eqref{eq:PH2:uncovered-count} each triple gives at most $(N+1)^{s}m^{d-\Delta}$ products of $O(d)$ gates.
Step~8 costs $(N+2)^{O(s+1)}\poly(d)\,m^{h}$.
All this is repeated for at most $\log_2M$ components.
The sum is \eqref{eq:PH2:composite-cost}.
The bit cost is polynomial in the encoding of the input and in the number of charged operations, because all explicit integers are residues modulo $M$ or the bounded carries of \cref{src:11.4:lem1}.
\end{proof}

The version with a conditioned overlap set also admits division.

\begin{corollary}\label{app:PH2:composite-conditioned}
In the situation of \cref{app:PH2:conditioned}, with all scopes used, let the factor entries be integers given by scalar DAGs and let $M\ge2$ be an integer given in binary.
There is a deterministic algorithm, which does not factor $M$, that either returns a coordinate $u$ with $F[u]\not\equiv0\pmod M$ or constructs a coefficient circuit for $F/M$, at a cost of at most
\begin{equation}\label{eq:PH2:composite-conditioned-cost}
(N+2)^{O(s+1)}\,\poly(d,\log(2M))\Bigl(m^{h}+\sum_{i=1}^{s}m^{\abs E+3\abs{P_i'}-2b_i'}+m^{d-\Delta}\Bigr),
\end{equation}
counted as in \cref{app:PH2:composite}.
\end{corollary}

\begin{proof}
For every label $e$ on $E$ the slice $F(\cdot,e)$ satisfies the hypotheses of \cref{app:PH2:composite} on the $d'=d-\abs E$ groups outside $E$, with the scopes $P_i'$ and the thresholds $b_i'$.
This was shown in the proof of \cref{app:PH2:conditioned} with \cref{app:PH2:delete}.
We run the algorithm of \cref{app:PH2:composite} for every slice.
If the run for a label $e$ returns a witness $u'$, then $(u',e)$ is a witness for $F$.
Otherwise we have a coefficient circuit $G_e$ for $F(\cdot,e)/M$ for every $e$, and
\[
\sum_{e\in[m]^{E}}\Bigl(\prod_{i\in E}x_{i,e_i}\Bigr)\,G_e
\]
is a coefficient circuit for $F/M$.

For the cost we arrange three things.
Firstly, the supplied scalar DAGs are annotated modulo $M$ once, as in Step~1 of the preceding proof.
The components of $M$ may differ from slice to slice, since each slice computes its own covers.
The annotation of a referenced entry modulo a divisor $n$ of $M$ is derived from the annotation modulo $M$ with a constant number of gates, so no supplied DAG is traversed again for a slice or for a component.
Secondly, the slices of the factor tables of Step~8 are now slices of a supplied table $f_{a,B}$ at labels on the groups of $B$ in $E$, in $P_i$ and in the scopes of $J\cup K$.
For a fixed factor and a fixed pair of a scope and a set these slices, over all labels and therefore over all $e$, still have together $m^{\abs B}$ entries.
Their circuits do not depend on the component, so they are built once and shared by all slices, at the cost $(N+2)^{O(s+1)}\poly(d)\,m^{h}$ in total.
Thirdly, each slice assembles its own quotient from its own components.
All other costs of \eqref{eq:PH2:composite-cost}, taken for $d'$ groups, are multiplied by $m^{\abs E}$.
This gives \eqref{eq:PH2:composite-conditioned-cost}.
\end{proof}

The regimes noted after \cref{app:PH2:conditioned} apply to \eqref{eq:PH2:composite-conditioned-cost} with the term exponent $O(s+1)$.
No algorithm for the quotient with a sublinear term exponent is claimed beyond the hypotheses of \cref{app:PH2:composite,app:PH2:composite-conditioned}.

\paragraph{Nested scopes and the repair of projections.}
Interpolation projections of two scopes that overlap do not commute in general, and the proof of \cref{app:PH2:cumulative} then breaks down.
For nested scopes the projections can be repaired.
Let $R\subset P$ be two scopes.
In a suitable basis of $V_R$ the projection of $R$ is diagonal: it keeps the basis vectors that belong to the pivots of $R$ and deletes the others.
We build the projection of $P$ so that it respects this splitting.
The labels on $P$ are divided into classes according to whether their part on $R$ is a pivot of $R$, and the list of $P$ is interpolated separately on each class.
This enlarges the space onto which the projection of $P$ projects, by a factor of at most two for every scope inside $P$, and it makes the two projections commute.
The construction needs a family of scopes in which any two members are disjoint or nested.
Such a family is called laminar.

Let $\mathcal L$ be a laminar family of $s$ nonempty sets of groups.
We call its members nodes.
A node $R$ is a descendant of a node $P$ if $R\subsetneq P$, and then $P$ is an ancestor of $R$.
Two nodes of which neither is a descendant of the other are disjoint.
We write $s_P$ for the number of nodes that are contained in $P$, the node $P$ included.
We fix an order $P_1,\dots,P_s$ of the nodes in which every node comes after its descendants, for instance by increasing size.
For every node $P$ let a list $\Lambda_P$ of at most $L_P$ tables on $P$ over the field $k$ be given.

The repair goes through the nodes in the fixed order.
For every node $P$ it produces a set $I_P\subseteq[m]^{P}$, which we call the mask of $P$, and two linear maps $C_P$ and $T_P$ of $V_P$.
Suppose that this has been done for all descendants of $P$, and let $R_1,\dots,R_j$ be the descendants of $P$ in the fixed order.
\begin{enumerate}[label=(R\arabic*)]
\item Every table $g\in\Lambda_P$ is replaced by $\tilde g=C_{R_j}\cdots C_{R_1}g$, where each $C_R$ acts on $V_P$ through the groups of $R$.
\item The signature of a label $x$ on $P$ is the vector of the $j$ bits that say, for each descendant $R$ of $P$, whether $x_R\in I_R$.
The labels with a given signature form a signature class.
There are at most $2^{s_P-1}$ classes.
\item For each signature class $\Gamma$ we apply \cref{app:PH2:interp} to the restrictions of the tables $\tilde g$ to $\Gamma$, which are vectors in $k^{\Gamma}$.
This gives pivots $I_{P,\Gamma}\subseteq\Gamma$ and an interpolation basis $(\ell_{P,\Gamma,v})_{v\in I_{P,\Gamma}}$.
We regard each $\ell_{P,\Gamma,v}$ as a table on $P$ that is zero outside $\Gamma$.
\item The mask is $I_P=\bigcup_\Gamma I_{P,\Gamma}$.
For a table $z$ on $P$ and a label $x$ in the class $\Gamma$ we put $(T_Pz)[x]=(C_Pz)[x]=z[x]$ if $x\in I_P$, and
\begin{equation}\label{eq:PH2:TC}
(T_Pz)[x]=z[x]+\sum_{v\in I_{P,\Gamma}}\ell_{P,\Gamma,v}[x]\,z[v],\qquad
(C_Pz)[x]=z[x]-\sum_{v\in I_{P,\Gamma}}\ell_{P,\Gamma,v}[x]\,z[v]
\end{equation}
if $x\notin I_P$.
\end{enumerate}
In terms of matrices, $T_P$ is the identity matrix in which the column of every pivot $v$ has been replaced by the table $\ell_{P,\Gamma,v}$.

For a node $P$ with the descendants $R_1,\dots,R_j$ we put
\[
\mathcal C_P=C_P\,C_{R_j}\cdots C_{R_1},
\]
a linear map of $V_P$, and we let $\Pi_P$ be the diagonal projection of $V_P$ onto the mask: $(\Pi_Pz)[x]=z[x]$ for $x\in I_P$ and $(\Pi_Pz)[x]=0$ otherwise.
The repaired projection of $P$ is
\begin{equation}\label{eq:PH2:QP}
Q_P=\mathcal C_P^{-1}\,\Pi_P\,\mathcal C_P .
\end{equation}
The map $\mathcal C_P$ is a change of coordinates: the table $\mathcal C_Pz$ consists of the coordinates of $z$ in the basis formed by the columns of $\mathcal C_P^{-1}$.
In these coordinates $Q_P$ keeps the entries at the mask and deletes the others.
For $x\in I_P$ we write
\[
\lambda_{P,x}=\mathcal C_P^{-1}e_x\in V_P,\qquad\phi_{P,x}=e_x^{*}\,\mathcal C_P ,
\]
so that $\phi_{P,x}$ is the linear form $z\mapsto(\mathcal C_Pz)[x]$ on $V_P$.

\begin{lemma}\label{app:PH2:repair}
The repair has the following properties, for every node $P$.
\begin{enumerate}[label=(\roman*)]
\item The maps $C_P$ and $T_P$ are inverse to each other.
Every entry of $C_Pz$ or of $T_Pz$ at a label $x$ is a combination of at most $L_P+1$ entries of $z$, at labels in the signature class of $x$.
\item $\abs{I_P}\le2^{s_P-1}L_P$.
\item For every $g\in\Lambda_P$ the table $\mathcal C_Pg$ vanishes outside $I_P$, and $Q_Pg=g$.
Hence $Q_PT=T$ for every tensor $T$ on $[d]$ that lies in the product of the span of $\Lambda_P$ with $V_{P^c}$.
\item On $V_{[d]}$ we have $Q_P=\mathcal C^{-1}\,\Pi_P\,\mathcal C$ with the one map $\mathcal C=C_{P_s}\cdots C_{P_1}$.
Hence the maps $Q_P$, $P\in\mathcal L$, are idempotent and commute with each other.
\item For a tensor $T$ on $[d]$,
\begin{equation}\label{eq:PH2:QP-on-T}
Q_PT=\sum_{x\in I_P}\lambda_{P,x}\otimes\phi_{P,x}(T),
\end{equation}
where $\phi_{P,x}(T)$ is the tensor on $P^c$ with the entries $(\phi_{P,x}\otimes e_w^{*})(T)$.
Each form $\phi_{P,x}$ is a combination of at most $\prod_{R\in\mathcal L,\ R\subseteq P}(L_R+1)$ coordinate forms $e_y^{*}$ with $y\in[m]^{P}$.
\item If the choices in \cref{app:PH2:interp} are made by a fixed rule, then $I_P$, $C_P$ and $T_P$ depend only on the lists $\Lambda_R$ of the nodes $R\subseteq P$.
\item Given the data of the descendants, the data of $P$ are computed with
\[
O\Bigl(m^{\abs P}L_P\Bigl(L_P+\sum_{R\subsetneq P}(L_R+1)\Bigr)+s_P\,m^{\abs P}\Bigr)
\]
operations, where $R$ runs over the descendants of $P$, and the formulas \eqref{eq:PH2:TC} are stored in space $O(m^{\abs P}(L_P+1))$.
\end{enumerate}
\end{lemma}

\begin{proof}
(i) Let $x$ be a label in the class $\Gamma$.
If $x$ is a pivot, both maps keep the entry at $x$.
If $x$ is not a pivot, then by \eqref{eq:PH2:TC} and because $T_P$ keeps the entries at the pivots,
\[
(C_PT_Pz)[x]=(T_Pz)[x]-\sum_{v\in I_{P,\Gamma}}\ell_{P,\Gamma,v}[x]\,(T_Pz)[v]=z[x]+\sum_{v}\ell_{P,\Gamma,v}[x]\,z[v]-\sum_{v}\ell_{P,\Gamma,v}[x]\,z[v]=z[x].
\]
The same computation gives $T_PC_P=\id$.
The formulas \eqref{eq:PH2:TC} involve the entry at $x$ and the entries at the pivots of the class of $x$, and a class has at most $L_P$ pivots by \cref{app:PH2:interp}(ii).

(ii) A signature has $s_P-1$ bits, so there are at most $2^{s_P-1}$ classes, each with at most $L_P$ pivots.

(iii) Let $g\in\Lambda_P$, so that $\mathcal C_Pg=C_P\tilde g$, and let $x$ be a label in the class $\Gamma$ that is not a pivot.
By \cref{app:PH2:interp}(ii) the restriction of $\tilde g$ to $\Gamma$ equals $\sum_{v\in I_{P,\Gamma}}\tilde g[v]\,\ell_{P,\Gamma,v}$.
Evaluating at $x$ and comparing with \eqref{eq:PH2:TC} gives $(C_P\tilde g)[x]=0$.
So $\Pi_P\mathcal C_Pg=\mathcal C_Pg$, and $Q_Pg=\mathcal C_P^{-1}\mathcal C_Pg=g$ by \eqref{eq:PH2:QP}.
The statement on tensors follows, because $Q_P$ acts on the factor $V_P$ only.

(iv) We need two facts on the way in which the maps $C_R$ and the projections $\Pi_P$ commute.
Firstly, let $R$ be a node that is disjoint from $P$.
Then $C_R$ commutes with $\Pi_P$, with $C_P$ and with $C_{R'}$ for every descendant $R'$ of $P$, since these maps act on groups outside $R$.
Secondly, let $R$ be an ancestor of $P$.
On $V_R$ the projection $\Pi_P$ is the diagonal projection onto the labels $x$ with $x_P\in I_P$.
This set of labels is a union of signature classes of $R$, because the bit of $P$ is part of the signature.
By (i) the map $C_R$ sends a table that is supported in a signature class to a table that is supported in the same class.
A map with this property commutes with the diagonal projection onto a union of classes.
So $C_R$ commutes with $\Pi_P$.

Now fix $P$ and write $\mathcal C=X\,C_P\,Y$, where $X$ is the product of the maps $C_R$ of the nodes after $P$ in the fixed order and $Y$ is the product for the nodes before $P$.
A node after $P$ is not a descendant of $P$, so it is disjoint from $P$ or an ancestor of $P$, and by the two facts $X$ commutes with $\Pi_P$.
Hence $\mathcal C^{-1}\Pi_P\mathcal C=Y^{-1}C_P^{-1}\,\Pi_P\,C_PY$.
A node before $P$ is not an ancestor of $P$, so it is a descendant of $P$ or disjoint from $P$.
By the first fact the factors of $Y$ that belong to nodes disjoint from $P$ commute with the factors of $Y$ that belong to descendants of $P$.
So $Y=Y_{\mathrm o}\,C_{R_j}\cdots C_{R_1}$, where $Y_{\mathrm o}$ is the product, in the fixed order, of the factors of the nodes disjoint from $P$.
The map $Y_{\mathrm o}$ acts on groups outside $P$ and commutes with $C_P^{-1}\Pi_PC_P$, so it cancels.
This gives $\mathcal C^{-1}\Pi_P\mathcal C=\mathcal C_P^{-1}\Pi_P\mathcal C_P=Q_P$.
The projections $\Pi_P$, extended to $V_{[d]}$, are diagonal in the coordinate basis.
So they are idempotent and commute, and the same holds for their conjugates $Q_P$ by the one map $\mathcal C$.

(v) For $z\in V_P$ we have $\Pi_P\mathcal C_Pz=\sum_{x\in I_P}(\mathcal C_Pz)[x]\,e_x$, hence $Q_Pz=\sum_{x\in I_P}\phi_{P,x}(z)\,\lambda_{P,x}$, and \eqref{eq:PH2:QP-on-T} is the extension to $V_{[d]}$.
For the support we write $\phi_{P,x}=e_x^{*}\,C_P\,C_{R_j}\cdots C_{R_1}$.
By (i) the form $e_x^{*}C_P$ is a combination of at most $L_P+1$ coordinate forms on $V_P$.
For a coordinate form $e_y^{*}$ on $V_P$ and a descendant $R$, the form $e_y^{*}C_R$ is the product of $e_{y_R}^{*}C_R$ on $V_R$ with the coordinate form of the part of $y$ outside $R$, so it is a combination of at most $L_R+1$ coordinate forms.
Composing with the maps one after the other multiplies these bounds.

(vi) The construction at $P$ reads the list $\Lambda_P$ and the data of the descendants of $P$, and nothing else.

(vii) By (i), applying $C_R$ to one table on $P$ costs $O(m^{\abs P}(L_R+1))$ operations, and (R1) does this for at most $L_P$ tables and for every descendant.
The signatures in (R2) need one lookup in the mask of each descendant for every label.
In (R3) the elimination in a class $\Gamma$ costs $O(\abs\Gamma L_P^{2})$ by \cref{app:PH2:interp}, and the classes partition $[m]^{P}$, so the eliminations cost $O(m^{\abs P}L_P^{2})$ in total.
The number of classes does not enter; only the sizes of the nonempty classes are charged.
Each of the $m^{\abs P}$ rows of \eqref{eq:PH2:TC} has at most $L_P+1$ coefficients.
\end{proof}

For the cumulative tests and for the quotient we need products of several repaired projections.
They are again given by the masks, and they are expanded over the maximal nodes all at once.
Expanding the projections one after the other would square the exponent of $N$.

\begin{lemma}\label{app:PH2:joint}
Let $J\subseteq\mathcal L$ be nonempty and let $\mathcal M(J)$ be the set of the nodes of $J$ that are maximal under inclusion.
The nodes of $\mathcal M(J)$ are pairwise disjoint.
For $R\in\mathcal M(J)$ let
\[
I_{R,J}=\{x\in I_R:\ x_P\in I_P\text{ for every }P\in J\text{ with }P\subsetneq R\}.
\]
Then the product $Q_J=\prod_{P\in J}Q_P$ satisfies
\begin{equation}\label{eq:PH2:joint}
Q_JT=\sum_{(x_R)}\ \sum_{w}\ c(x,w)\ \bigotimes_{R\in\mathcal M(J)}\lambda_{R,x_R}\otimes e_w,\qquad
c(x,w)=\Bigl(\bigotimes_{R\in\mathcal M(J)}\phi_{R,x_R}\otimes e_w^{*}\Bigr)(T),
\end{equation}
for every tensor $T$ on $[d]$, where $x=(x_R)_{R\in\mathcal M(J)}$ runs over $\prod_RI_{R,J}$ and $w$ over the labels on the groups outside the nodes of $\mathcal M(J)$.
Moreover $c(x,w)$ is also the value of the same linear form on $Q_JT$.
In particular $Q_JT=0$ if all numbers $c(x,w)$ vanish.
\end{lemma}

\begin{proof}
Two distinct maximal nodes are not nested, so they are disjoint, and every node of $J$ lies in one maximal node.
By \cref{app:PH2:repair}(iv),
\[
Q_J=\mathcal C^{-1}\Bigl(\prod_{P\in J}\Pi_P\Bigr)\mathcal C=\prod_{R\in\mathcal M(J)}\mathcal C^{-1}\,\Pi_{R,J}\,\mathcal C,\qquad\Pi_{R,J}=\prod_{P\in J,\ P\subseteq R}\Pi_P .
\]
On $V_R$ the map $\Pi_{R,J}$ is the diagonal projection onto the labels in $I_{R,J}$.
The argument of \cref{app:PH2:repair}(iv) applies to $\Pi_{R,J}$ in place of $\Pi_R$: the maps $C_{R'}$ of the ancestors $R'$ of $R$ commute with $\Pi_P$ for every $P\subseteq R$, and the maps of the nodes disjoint from $R$ commute with everything that acts on $V_R$.
Hence
\[
\mathcal C^{-1}\,\Pi_{R,J}\,\mathcal C=\mathcal C_R^{-1}\,\Pi_{R,J}\,\mathcal C_R=\sum_{x\in I_{R,J}}\lambda_{R,x}\,\phi_{R,x},
\]
where $\lambda_{R,x}\,\phi_{R,x}$ denotes the map $z\mapsto\phi_{R,x}(z)\,\lambda_{R,x}$ of $V_R$.
These maps act on the disjoint sets $R\in\mathcal M(J)$, and their product is \eqref{eq:PH2:joint}.
For $x\in I_{R,J}$ we have
\[
\phi_{R,x}\,\mathcal C_R^{-1}\Pi_{R,J}\mathcal C_R=e_x^{*}\,\Pi_{R,J}\,\mathcal C_R=e_x^{*}\,\mathcal C_R=\phi_{R,x},
\]
so the form $\bigotimes_R\phi_{R,x_R}\otimes e_w^{*}$ takes the same value on $T$ and on $Q_JT$.
\end{proof}

We can now state the test for laminar scopes that are blocks of the terms.

\begin{theorem}\label{app:PH2:laminar}
Let $F=\sum_{a=1}^{N}H_a$ be a sum of partition products on $d$ groups of alphabet $[m]$ with all blocks of size at most $h$.
Let $\mathcal L$ be a laminar family of $s$ nonempty sets of groups and let $b\ge1$ be an integer.
Suppose that every term $a$ has a block $P_a\in\pi_a$ that belongs to $\mathcal L$ and has at least $b$ groups, and that every member of $\mathcal L$ is the block $P_a$ of some term.
\begin{enumerate}[label=(\roman*)]
\item If the factor tables are explicit tables over a field $k$, there is a deterministic zero test with witness of cost at most
\begin{equation}\label{eq:PH2:laminar-cost}
(N+2)^{O(s+1)}\,\poly(d)\,\bigl(m^{h}+m^{d-b}\bigr)
\end{equation}
operations in $k$.
The test evaluates linear combinations of at most $(N+1)^{s}$ coefficients of $F$, and the witness is a coordinate that occurs in a combination with a nonzero value.
\item If the factor entries are integers given by scalar DAGs and $M\ge2$ is an integer given in binary, there is a deterministic algorithm, which does not factor $M$, that either returns a coordinate $u$ with $F[u]\not\equiv0\pmod M$ or constructs a coefficient circuit for $F/M$.
Its cost is \eqref{eq:PH2:laminar-cost} times $\poly(\log(2M))$, counted as in \cref{app:PH2:composite}, and no bound on the expanded heights of the input is needed.
\end{enumerate}
In both parts the factors of a term outside its block $P_a$ are arbitrary.
\end{theorem}

If $s=o(d)$, $b\ge\gamma d$ and $h\le(1-\eta)d$ for fixed $\gamma,\eta>0$, the term exponent in \eqref{eq:PH2:laminar-cost} is sublinear and the exponent of $m$ is at most $(1-\min(\gamma,\eta))d$.
For a fixed number $s$ of scopes the term exponent is a constant.
The scopes may be nested blocks of size up to $h$, which is a different geometry from the small disjoint scopes of \cref{app:PH2:cumulative}, and no overlap set is conditioned.
The family must be laminar.
If all chosen blocks have the same size, as for balanced cuts, distinct blocks are never nested, and the theorem then covers only blocks that are pairwise disjoint.

\begin{proof}[Proof of \cref{app:PH2:laminar}(i)]
Write $H_a=f_a\otimes W_a$, where $f_a$ is the factor of the term $a$ on the block $P_a$ and $W_a$ is the product of its other factors.
For a node $P$ let $\Lambda_P$ be the list of the tables $f_a$ with $P_a=P$, so that $L_P\le N$, and carry out the repair.
Every node is a block of the input, so $\abs P\le h$, and by \cref{app:PH2:repair}(vii) the repair costs $O\bigl(s^{2}(N+1)^{2}m^{h}\bigr)$ operations for all nodes together.

By \cref{app:PH2:repair}(iii) and (iv) the maps $Q_P$ commute and $Q_{P_a}H_a=H_a$ for every term.
\Cref{app:PH2:annihilator} with $\Phi_a=Q_{P_a}$ shows that $F=0$ as soon as $Q_PF=0$ for every node $P$.
By \eqref{eq:PH2:QP-on-T} this holds when
\begin{equation}\label{eq:PH2:probe}
(\phi_{P,x}\otimes e_w^{*})(F)=\sum_{y}\phi_{P,x}[y]\,F[y,w]
\end{equation}
vanishes for every node $P$, every $x\in I_P$ and every label $w$ on $P^c$.
Here $\phi_{P,x}=\sum_y\phi_{P,x}[y]\,e_y^{*}$, and by \cref{app:PH2:repair}(v) the sum has at most $(N+1)^{s_P}$ labels $y$ on $P$.
We call \eqref{eq:PH2:probe} a probe.
The test computes all probes, each coefficient $F[y,w]$ from the product formula with $O(Nd)$ operations.
If a probe is nonzero, one of its coefficients $F[y,w]$ is nonzero, and the test returns the coordinate $(y,w)$.
If all probes vanish, then $F=0$.
Conversely all probes vanish when $F=0$.

The coefficients $\phi_{P,x}[y]$ are computed by composing the stored formulas \eqref{eq:PH2:TC} of $C_P$ and of the descendants, which costs $\poly(d)\,s_P(N+1)^{s_P}$ operations for one pivot $x$.
By \cref{app:PH2:repair}(ii) there are at most
\[
\sum_{P\in\mathcal L}\abs{I_P}\,m^{d-\abs P}\le s\,2^{s}N\,m^{d-b}
\]
probes, since every node has at least $b$ groups.
Each probe needs at most $(N+1)^{s}$ coefficients of $F$.
Together with the repair and with the reading of the input this is \eqref{eq:PH2:laminar-cost}.
No tensor on $[d]$ is transformed.
The maps $Q_P$ and $\mathcal C$ occur only in the proof, and the test computes local formulas and probes.
\end{proof}

For part (ii) the repair is carried out modulo a component of $M$, with the free covers of \cref{app:PH2:cover} in place of the bases of \cref{app:PH2:interp}.
The quotient is then assembled from the identity
\begin{equation}\label{eq:PH2:incl-excl}
F=\sum_{\varnothing\neq J\subseteq\mathcal L}(-1)^{\abs J+1}\,Q_JF+\prod_{P\in\mathcal L}(\id-Q_P)\,F ,
\end{equation}
which is the expansion of the product of the maps $\id-Q_P$.
The tensors $Q_JF$ are divisible by the component because the probes vanish, and the last term is divisible because each $Q_{P_a}$ fixes the factor $f_a$ modulo the component.

\begin{proof}[Proof of \cref{app:PH2:laminar}(ii)]
Step 1: the repair modulo a divisor of $M$.
The scalars are annotated as in Step~1 of the proof of \cref{app:PH2:composite}.
Let $n\ge2$ be a divisor of $M$.
We carry out the repair with the lists $\Lambda_P$ of the proof of (i), reduced modulo $n$, and with the following change in (R3).
For each signature class $\Gamma$ we apply \cref{app:PH2:cover}(i) and (ii), with the modulus $n$, to the restrictions of the tables $\tilde g$ to $\Gamma$.
If (ii) returns a factorization of $n$ into two coprime factors, the repair modulo $n$ is abandoned, and the repair is started again modulo each of the two factors.
Otherwise we obtain pivots $I_{P,\Gamma}\subseteq\Gamma$, at most $N$ in number, and tables $\ell_{P,\Gamma,v}$ modulo $n$ with the entry $1$ at their own pivot and $0$ at the other pivots of $\Gamma$, such that every restricted table $\tilde g$ satisfies $\tilde g=\sum_v\tilde g[v]\,\ell_{P,\Gamma,v}$ on $\Gamma$ modulo $n$.
We lift the entries of $\ell_{P,\Gamma,v}$ to $[0,n)$ and extend the table by zero outside $\Gamma$.
The entries $0$ and $1$ at the pivots and the zeros outside $\Gamma$ are kept as integers by the lift.
With these integer tables we define $T_P$ and $C_P$ by \eqref{eq:PH2:TC}, and then $\mathcal C_P$, $\Pi_P$, $Q_P$, $\lambda_{P,x}$ and $\phi_{P,x}$ as before.
All of them have integer entries.

The proofs of \cref{app:PH2:repair}(i), (ii), (iv), (v) and of \cref{app:PH2:joint} use only the formulas \eqref{eq:PH2:TC}, the values of the tables $\ell_{P,\Gamma,v}$ at the pivots and their vanishing outside $\Gamma$.
So these statements hold over $\Z$, with $L_P=N$: the maps $C_P$ and $T_P$ are inverse to each other as integer maps, and the maps $Q_P$ are commuting idempotents over $\Z$.
The proof of \cref{app:PH2:repair}(iii) gives $(C_P\tilde g)[x]\equiv0\pmod n$ for every label $x$ outside the mask.
Hence, for every term $a$ and for $P=P_a$,
\begin{equation}\label{eq:PH2:laminar-defect}
f_a-Q_Pf_a=\mathcal C_P^{-1}\,(\id-\Pi_P)\,\mathcal C_Pf_a\equiv0\pmod n ,
\end{equation}
and $Q_{P_a}H_a\equiv H_a\pmod n$.

We start with $n=M$.
The moduli at which the repair is completed are pairwise coprime with product $M$.
We call them again the components of $M$.
As in the proof of \cref{app:PH2:cover}(iii) there are at most $\log_2M$ components and fewer than $2\log_2M$ runs of the repair.
A run costs $\poly(N,d,s,\log(2M))\,m^{h}$ operations by \cref{app:PH2:repair}(vii) and \cref{app:PH2:cover}.
We fix a component $n$.

Step 2: the test modulo $n$.
We compute the probes \eqref{eq:PH2:probe} modulo $n$.
If a probe is nonzero modulo $n$, one of its coefficients satisfies $F[y,w]\not\equiv0\pmod n$, hence $F[y,w]\not\equiv0\pmod M$, and the algorithm returns $(y,w)$.
If all probes vanish modulo $n$, then $Q_PF\equiv0\pmod n$ for every node by \eqref{eq:PH2:QP-on-T}, and \cref{app:PH2:annihilator} over $\Z/n\Z$ gives $F\equiv0\pmod n$.
The count of the probes is that of part (i).
From now on we assume that all probes vanish modulo $n$.

Step 3: primal tables and shared slices.
For every node $P$ and every $x\in I_P$ we write out the table $\lambda_{P,x}=T_{R_1}\cdots T_{R_j}T_Pe_x$ on $P$ by applying the stored formulas, at a cost of $O(s_P(N+1)m^{\abs P})$ operations for one pivot.
We also write out the coefficients of the forms $\phi_{P,x}$.
By \cref{app:PH2:repair}(ii) and (v) this costs $(N+2)^{O(s+1)}\poly(d)\,m^{h}$ operations for all nodes and pivots, the circuits of the tables $\lambda_{P,x}$ included.
It is done once, and not for every label on a complement.

Let $J\subseteq\mathcal L$ be nonempty and let $H=\prod_Bg_B$ be a partition product on $[d]$.
By \eqref{eq:PH2:joint},
\begin{equation}\label{eq:PH2:joint-on-product}
Q_JH=\sum_{(x_R)}\ \sum_{(y_R)}\ \prod_{R\in\mathcal M(J)}\phi_{R,x_R}[y_R]\ \bigotimes_{R\in\mathcal M(J)}\lambda_{R,x_R}\otimes H\bigl((y_R)_R,\cdot\bigr),
\end{equation}
where $x_R$ runs over $I_{R,J}$, $y_R$ runs over the labels on $R$ in the support of $\phi_{R,x_R}$, and the last factor is the slice of $H$ at the labels $y_R$ on the maximal nodes.
This slice is the product of the slices of the factors $g_B$ at the labels on the groups of $B$ inside the maximal nodes.
So $Q_JH$ is a sum of products of tables on disjoint sets of groups.
The number of tuples $(x_R)$ is at most $\prod_R\abs{I_R}\le(N+2)^{2s}$, and the number of tuples $(y_R)$ is at most $(N+1)^{\sum_Rs_R}\le(N+1)^{s}$, because the sets of the nodes inside distinct maximal nodes are disjoint.
Thus the exponent of $N$ is $O(s)$ for the whole product $Q_J$.
For a fixed factor $g_B$ and a fixed $J$ the slices of $g_B$ that occur depend only on the label on the groups of $B$ inside the maximal nodes, and over all these labels they have together $m^{\abs B}$ entries.
We build the circuit of each slice once and refer to it by this label.
Then all the tensors $Q_JH$, for one product $H$ with blocks of size at most $h$ and for all $J$, are compiled at a cost of $(N+2)^{O(s)}\poly(d)\,m^{h}$.

Step 4: the terms of \eqref{eq:PH2:incl-excl} with a nonempty $J$.
Since all probes vanish modulo $n$, we have $Q_PF\equiv0\pmod n$ for every node, and therefore $Q_JF\equiv0\pmod n$ for every nonempty $J$, the maps $Q_P$ being integer maps.
Apply \eqref{eq:PH2:joint} to $T=F$.
By the last statement of \cref{app:PH2:joint} the number $c(x,w)$ is the value of an integer linear form on $Q_JF$, so it is divisible by $n$.
It is a combination of at most $(N+1)^{s}$ coefficients of $F$, which we evaluate on scalars annotated modulo $n$, and its quotient node computes $c(x,w)/n$.
Hence
\[
\frac{Q_JF}{n}=\sum_{(x_R)}\ \sum_{w}\ \frac{c(x,w)}{n}\ \bigotimes_{R\in\mathcal M(J)}\lambda_{R,x_R}\otimes e_w
\]
is compiled as a sum of scalars times products of shared tables and a monomial.
A nonempty $J$ contains a node with at least $b$ groups, so there are at most $m^{d-b}$ labels $w$.
With at most $2^{s}$ sets $J$ this step costs $(N+2)^{O(s+1)}\poly(d)\,m^{d-b}$.

Step 5: the last term of \eqref{eq:PH2:incl-excl}.
For every term $a$ we compute the integer table
\[
Y_a=\frac{f_a-Q_{P_a}f_a}{n}
\]
on $P_a$, which is possible by \eqref{eq:PH2:laminar-defect}.
We apply the stored formulas of $\mathcal C_{P_a}$, the mask and the stored formulas of $\mathcal C_{P_a}^{-1}$ to the table $f_a$ on annotated scalars and take quotient nodes.
All these maps have at most $N+1$ coefficients in each row, so this costs $\poly(N,s,d)\,m^{\abs{P_a}}$.
Since $Q_{P_a}$ acts on the factor $f_a$ of $H_a=f_a\otimes W_a$ only,
\[
\frac1n\prod_{P\in\mathcal L}(\id-Q_P)\,H_a=\prod_{P\neq P_a}(\id-Q_P)\,(Y_a\otimes W_a)=\sum_{J\subseteq\mathcal L\setminus\{P_a\}}(-1)^{\abs J}\,Q_J\,(Y_a\otimes W_a).
\]
The tensor $Y_a\otimes W_a$ is a partition product with the partition of $H_a$, in which the factor $f_a$ has been replaced by the table $Y_a$ on the same block.
So every $Q_J(Y_a\otimes W_a)$ is compiled by Step~3, and the signs are integers.
Summing over the terms gives a circuit for the last term of \eqref{eq:PH2:incl-excl} divided by $n$, at a cost of $(N+2)^{O(s+1)}\poly(d)\,m^{h}$.

Step 6: assembly.
By \eqref{eq:PH2:incl-excl} the circuits of Steps~4 and~5 add up to a coefficient circuit for $F/n$.
It has no division gate, and its products join disjoint sets of groups.
If the test rejects for some component, the algorithm returns the witness.
Otherwise the circuits $G_j$ for $F/n_j$ are combined as in Step~9 of the proof of \cref{app:PH2:composite}: with integers $c_j$ such that $\sum_jc_j\,(M/n_j)=1$ we get $\sum_jc_jG_j=F/M$.
The costs of Steps~1 to~5, for at most $\log_2M$ components, add up to \eqref{eq:PH2:laminar-cost} times $\poly(\log(2M))$.
\end{proof}

The repair uses that the family is laminar in two places: incomparable scopes are disjoint, and the change of coordinates at an ancestor keeps the masks of all its descendants.
For scopes that cross, this construction is not available.
If the lists at the nodes are longer than $N$, the proof of part (i) goes through with the number $L_P+1$ of coefficients in a row in place of $N+1$, and the cost then depends on the product of these numbers along each chain of nested nodes.
The next two tests use this.

\paragraph{Nested scopes with rank budgets.}
In \cref{app:PH2:laminar} a term is attached to a node only if the node is one of its blocks.
We now allow a term to be attached to a node $P$ when it has low rank across the cut $P\mid P^c$, measured by the rank exponent \eqref{eq:PH2:deficit}.
The lists of the repair are then the short lists of \cref{app:PH2:short-list}, and they have about $m^{r_P}$ members per term instead of one, where $r_P$ is a bound for the rank exponent.
The blocks of the terms need not be nested, and they may cross each other; only the supplied nodes form a laminar family.
In this test every term uses one node.

\begin{theorem}\label{app:PH2:budget}
Let $F=\sum_{a=1}^{N}H_a$ be a sum of partition products on $d$ groups of alphabet $[m]$, with explicit factor tables over a field $k$ and with all blocks of size at most $h$.
Let $\mathcal L$ be a laminar family of $s$ nonempty sets of groups.
Suppose that every term $a$ is assigned to a node $P_a\in\mathcal L$, that every node is assigned at least one term, and that nonnegative integers $r_P$, $P\in\mathcal L$, satisfy
\begin{equation}\label{eq:PH2:budget-hyp}
w_a(P_a)=\sum_{B\in\pi_a}\min\{\abs{B\cap P_a},\,\abs{B\setminus P_a}\}\le r_{P_a}\qquad\text{for every term }a .
\end{equation}
For a node $P$ put $R_P=\sum_{R\in\mathcal L,\ R\subseteq P}r_R$, and let
\begin{equation}\label{eq:PH2:budget-exponents}
\alpha=\max_{P\in\mathcal L}\Bigl(\abs P+r_P+\max_{R\in\mathcal L,\ R\subseteq P}r_R\Bigr),\qquad
\beta=\min_{P\in\mathcal L}\bigl(\abs P-r_P-R_P\bigr),
\end{equation}
where both inner ranges include the node $P$ itself.
Then there is a deterministic zero test with witness of cost at most
\begin{equation}\label{eq:PH2:budget-cost}
(N+2)^{O(s+1)}\,\poly(d)\,\bigl(m^{h}+m^{\alpha}+m^{d-\beta}\bigr)
\end{equation}
operations in $k$.
The test evaluates linear combinations of coefficients of $F$, each of at most $(N+1)^{s}m^{R_P}$ coefficients for some node $P$, and the witness is a coordinate that occurs in a combination with a nonzero value.
\end{theorem}

Let $\eta,\gamma,\rho>0$ be fixed with $2\rho<\min(\gamma,\eta)$.
If $s=o(d)$, $h\le(1-\eta)d$, $\gamma d\le\abs P\le(1-\eta)d$ for every node, and $\sum_Pr_P\le\rho d$, then $\alpha\le(1-\eta+2\rho)d$ and $d-\beta\le(1-\gamma+2\rho)d$, because $r_P+R_P$ and $r_P+\max_Rr_R$ are at most $2\rho d$.
So the term exponent is sublinear, and the exponent of $m$ in \eqref{eq:PH2:budget-cost} is at most $\bigl(1-\min(\gamma-2\rho,\eta-2\rho)\bigr)d$.
This covers nested scopes even when the blocks of the terms that are assigned to them cross each other.
For $r_P=0$ and nodes that are blocks of the terms, \cref{app:PH2:budget} gives \cref{app:PH2:laminar}(i) again.
No circuit for a quotient is claimed in this situation.

\begin{proof}
Step 1: lists.
For a node $P$ let $\Lambda_P$ be the union of the short lists at $P$, in the sense of \cref{app:PH2:short-list} with $U=[d]$, of all terms assigned to $P$.
A term contributes $m^{w_a(P)}\le m^{r_P}$ tables by \eqref{eq:PH2:budget-hyp}, so $\Lambda_P$ has at most $L_P=Nm^{r_P}$ members, and it is written out with $O(Nd\,m^{\abs P+r_P})$ operations once the supplied tables have been read.
By the expansion \eqref{eq:PH2:expansion}, every term assigned to $P$ lies in the product of the span of $\Lambda_P$ with $V_{P^c}$.
This holds whatever the blocks of the term are.

Step 2: repair.
We carry out the repair with these lists.
By \cref{app:PH2:repair}(vii) the data of a node $P$ cost
\[
O\Bigl(m^{\abs P}L_P\Bigl(L_P+\sum_{R\subsetneq P}(L_R+1)\Bigr)+s\,m^{\abs P}\Bigr)
\le O\bigl(s\,(N+1)^{2}\bigr)\,m^{\abs P+r_P+\max_{R\subseteq P}r_R},
\]
which is at most $O(s(N+1)^{2})\,m^{\alpha}$.
By \cref{app:PH2:repair}(iii) and (iv) the maps $Q_P$ commute, and $Q_{P_a}H_a=H_a$ for every term by Step~1.
By \cref{app:PH2:annihilator} with $\Phi_a=Q_{P_a}$, the tensor $F$ is zero as soon as $Q_PF=0$ for every node.

Step 3: probes.
For every node $P$, every $x\in I_P$ and every label $w$ on $P^c$ the test computes the probe $(\phi_{P,x}\otimes e_w^{*})(F)$ of \eqref{eq:PH2:probe}.
By \cref{app:PH2:repair}(v) the form $\phi_{P,x}$ involves at most
\[
\prod_{R\in\mathcal L,\ R\subseteq P}(L_R+1)\le(N+1)^{s_P}\,m^{R_P}
\]
coordinates on $P$.
Its coefficients are obtained by composing the stored formulas \eqref{eq:PH2:TC} along the nodes inside $P$, with at most $s$ times this many operations.
If a probe is nonzero, one of the coefficients of $F$ that it uses is nonzero, and its coordinate is returned.
If all probes vanish, then $Q_PF=0$ for every node by \eqref{eq:PH2:QP-on-T}, and $F=0$ by Step~2.

Step 4: the cost.
By \cref{app:PH2:repair}(ii) a node has at most $2^{s-1}Nm^{r_P}$ pivots, so there are at most $2^{s-1}Nm^{r_P}\,m^{d-\abs P}$ probes at the node $P$.
Each probe needs at most $(N+1)^{s}m^{R_P}$ coefficients of $F$, each at a cost of $O(Nd)$, and the expansion of its form costs no more.
So the probes at $P$ cost $(N+2)^{O(s)}\poly(d)\,m^{d-\abs P+r_P+R_P}$, and $d-\abs P+r_P+R_P\le d-\beta$.
Together with the reading of the input and with Steps~1 and~2 this is \eqref{eq:PH2:budget-cost}.
No tensor on $[d]$ and no primal table $\lambda_{P,x}$ is written out.
\end{proof}

A term satisfies \eqref{eq:PH2:budget-hyp} in particular when one of its blocks almost fills the node.

\begin{corollary}\label{app:PH2:near-laminar}
In \cref{app:PH2:budget}, replace \eqref{eq:PH2:budget-hyp} by the following hypothesis: every term $a$ has a block $B_a\in\pi_a$ with $B_a\subseteq P_a$ and $\abs{P_a\setminus B_a}\le r_{P_a}$.
Then the conclusion of \cref{app:PH2:budget} holds.
\end{corollary}

\begin{proof}
The block $B_a$ contributes $\min\{\abs{B_a},0\}=0$ to $w_a(P_a)$.
Every other block $B$ of $\pi_a$ contributes at most $\abs{B\cap P_a}$, and these sets are disjoint subsets of $P_a\setminus B_a$.
So $w_a(P_a)\le\abs{P_a\setminus B_a}\le r_{P_a}$, which is \eqref{eq:PH2:budget-hyp}.
\end{proof}

Thus a family of large blocks that cross each other can be tested, provided each of them is almost equal to one of a few nested supersets, with a small total excess.

\begin{example}\label{app:PH2:ex-budget}
Let $P\subset P'$ be two sets of groups with $\abs P=\floor{d/3}$ and $\abs{P'}=\floor{d/2}$, and let $r_P=r_{P'}=r=\floor{d/100}$.
The input may contain any number of products along cuts $C\mid C^c$ of the groups such that $C\subseteq P$ and $\abs{P\setminus C}\le r$, or $C\subseteq P'$ and $\abs{P'\setminus C}\le r$.
The sets $C$ of the first kind may cross each other, and so may the sets of the second kind.
A set of the second kind also crosses a set of the first kind as soon as it does not contain it, that is, when one of the groups of $P'$ that it omits lies in the set of the first kind.
By \cref{app:PH2:near-laminar} every term is covered, with $s=2$.
Here $\alpha\le d/2+2r$, $\beta=\min(\abs P-2r,\ \abs{P'}-3r)=\abs P-2r$ for large $d$, and the largest block has at most $d-\abs P+r$ groups.
So \cref{app:PH2:budget} gives a zero test with witness of cost $(N+2)^{O(1)}\poly(d)\,m^{2d/3+d/50+1}$.
The complementary blocks $C^c$ have up to about $2d/3$ groups, and they are still admissible with a fixed saving.
\end{example}

\paragraph{Nested scopes with guard groups.}
The last test of this part combines the three extensions: several scopes for one term as in \cref{app:PH2:cumulative}, conditioning on groups as in \cref{app:PH2:conditioned}, and nested scopes with rank budgets as in \cref{app:PH2:budget}.
Each scope consists of two parts.
The mutable part $U_i$ is the set of groups on which the projection acts.
The guard part $E_i$ is a set of groups whose labels are fixed when the projection is built.
Only the mutable parts must form a laminar family.
The guard parts are arbitrary subsets of a common guard set $E$ that is disjoint from all mutable parts, and the sets $U_i\cup E_i$ may cross.
The repaired projection of a node is built for every label on the guard groups of the nodes inside it, and not for every label on all of $E$.
This keeps the cost of the construction small when $E$ is large.

\begin{theorem}\label{app:PH2:guarded}
Let $F=\sum_{a=1}^{N}H_a$ be a sum of partition products on $d$ groups of alphabet $[m]$, with explicit factor tables over a field $k$ and with all blocks of size at most $h$.
Let $E\subseteq[d]$, let $U_1,\dots,U_s$ be distinct nonempty subsets of $[d]\setminus E$ that form a laminar family, and let $E_1,\dots,E_s\subseteq E$ be arbitrary.
For every term $a$ let $S_a\subseteq[s]$ be a nonempty set, and suppose that every $i\in[s]$ lies in some $S_a$.
Let $r_1,\dots,r_s$ be nonnegative integers such that
\begin{equation}\label{eq:PH2:guarded-hyp}
\sum_{B\in\pi_a}\min\bigl\{\abs{B\cap U_i},\ \abs{B\setminus(U_i\cup E_i)}\bigr\}\le r_i\qquad\text{whenever }i\in S_a .
\end{equation}
For $i\in[s]$ put
\[
G_i=\bigcup_{j:\ U_j\subseteq U_i}E_j,\qquad R_i=\sum_{j:\ U_j\subseteq U_i}r_j ,
\]
where $j=i$ is included.
For $S\subseteq[s]$ let $\mathcal M(S)$ be the set of the $i\in S$ for which $U_i$ is maximal under inclusion among the sets $U_j$, $j\in S$.
Let
\begin{equation}\label{eq:PH2:guarded-exponents}
\alpha=\max_{i}\Bigl(\abs{U_i}+\abs{G_i}+r_i+\max_{j:\ U_j\subseteq U_i}r_j\Bigr),\qquad
\beta=\min_{a}\sum_{i\in\mathcal M(S_a)}\bigl(\abs{U_i}-r_i-R_i\bigr).
\end{equation}
Then there is a deterministic zero test with witness of cost at most
\begin{equation}\label{eq:PH2:guarded-cost}
(N+2)^{O(s+1)}\,\poly(d)\,\bigl(m^{h}+m^{\alpha}+m^{d-\beta}\bigr)
\end{equation}
operations in $k$.
The test makes one subset test for each distinct set among $S_1,\dots,S_N$, so at most $\min(N,2^{s})$ of them.
It evaluates linear combinations of at most $(N+1)^{s}m^{\sum_ir_i}$ coefficients of $F$, and the witness is a coordinate that occurs in a combination with a nonzero value.
\end{theorem}

If $s=o(d)$, $h\le(1-\epsilon_0)d$, $\alpha\le(1-\epsilon_0)d$ and $\beta\ge\epsilon_1d$ for fixed $\epsilon_0,\epsilon_1>0$, the term exponent of \eqref{eq:PH2:guarded-cost} is sublinear and the exponent of $m$ is at most $(1-\min(\epsilon_0,\epsilon_1))d$.
The guard set $E$ may be much larger than some of the mutable parts.
The mutable parts may all be sublinear in $d$, provided every term has enough pairwise disjoint maximal nodes in its set $S_a$ to reach the cumulative quantity $\beta$.
No circuit for a quotient is claimed in this situation.

The proof follows the proof of \cref{app:PH2:budget}, with two changes.
The lists, the masks and the changes of coordinates of a node are computed separately for every label on the guard groups $G_i$ of its subtree, and for a fixed label on all of $E$ these data form one run of the repair on the groups outside $E$.
The projections of the nodes in $S_a$ are tested together through the joint projections of \cref{app:PH2:joint}, so that the savings of disjoint maximal nodes add up.

\begin{proof}
We write $E^{c}=[d]\setminus E$.
For a label $e$ on $E$ and a tensor $T$ on $[d]$, the slice $T(\cdot,e)$ is a tensor on $E^{c}$.

Step 1: lists on guard fibers.
Let $i\in[s]$ and let $g$ be a label on $E_i$.
For every term $a$ with $i\in S_a$, the slice $H_a(\cdot,g)$ is a partition product on $[d]\setminus E_i$ with the blocks $B\setminus E_i$; the blocks inside $E_i$ give scalars.
Its factors are slices of the supplied tables at $g$.
Since $U_i$ is disjoint from $E_i$, its rank exponent at $U_i$ is
\[
\sum_{B\in\pi_a}\min\bigl\{\abs{B\cap U_i},\ \abs{(B\setminus E_i)\setminus U_i}\bigr\}\le r_i
\]
by \eqref{eq:PH2:guarded-hyp}.
Let $\Lambda_i(g)$ be the union of the short lists at $U_i$ of these slices, given by \cref{app:PH2:short-list} with $U=[d]\setminus E_i$ and $P=U_i$.
It has at most $L_i=Nm^{r_i}$ members.
All lists of the node $i$, for the $m^{\abs{E_i}}$ labels $g$, are written out with $O(Nd\,m^{\abs{E_i}+\abs{U_i}+r_i})$ lookups of entries of the supplied tables.

We claim that for every label $e$ on $E$ and every term $a$ with $i\in S_a$, the slice $H_a(\cdot,e)$ lies in the product of the span of $\Lambda_i(e|_{E_i})$ with $V_{E^{c}\setminus U_i}$.
Indeed, write $g=e|_{E_i}$ and let $H_a(\cdot,g)=\sum_\iota v_\iota\otimes W_\iota$ be the expansion at $U_i$, with $v_\iota$ on $U_i$ and $W_\iota$ on $([d]\setminus E_i)\setminus U_i$.
This set contains the groups of $E\setminus E_i$.
Taking the slice at the labels of $e$ on $E\setminus E_i$ gives $H_a(\cdot,e)=\sum_\iota v_\iota\otimes W_\iota(e|_{E\setminus E_i},\cdot)$, which proves the claim.
Fixing more groups of the complement only selects some of the columns of the flattening, and the list of the node does not have to depend on the labels on $E\setminus E_i$.

Step 2: repair on the guard fibers of the subtrees.
We fix an order of the nodes in which every node comes after the nodes whose mutable parts it contains.
If $U_j\subseteq U_i$ then $E_j\subseteq G_i$ and $G_j\subseteq G_i$.
For every node $i$, in this order, and for every label $g$ on $G_i$, we carry out the repair step (R1)--(R4) at $U_i$ with the list $\Lambda_i(g|_{E_i})$.
For each node $j$ with $U_j\subsetneq U_i$ we use the data computed for the label $g|_{G_j}$.
This gives a mask $I_i(g)\subseteq[m]^{U_i}$ and maps $C_i(g)$ and $T_i(g)$ of $V_{U_i}$.
By induction along the order, these data depend on $g$ only, that is, on the labels on $G_i$, and not on the labels on the rest of $E$.

Now fix a label $e$ on $E$, and give each node $i$ the data for $e|_{G_i}$ and the list $\Lambda_i(e|_{E_i})$.
At the node $i$ these data were computed from the data of the nodes $j$ with $U_j\subsetneq U_i$ for the labels $(e|_{G_i})|_{G_j}=e|_{G_j}$, which are the data that these nodes have at $e$.
So, for the fixed $e$, the data of all nodes form one run of the repair for the laminar family $U_1,\dots,U_s$ on the groups $E^{c}$, with the lists $\Lambda_i(e|_{E_i})$.
\Cref{app:PH2:repair,app:PH2:joint} apply to this run.
Let $Q_i(e)$ be its projections, which are commuting idempotents of $V_{E^{c}}$.
By \cref{app:PH2:repair}(iii) and the claim of Step~1, $Q_i(e)H_a(\cdot,e)=H_a(\cdot,e)$ whenever $i\in S_a$.

The cost of Step~2 for one node and one label $g$ is that of \cref{app:PH2:repair}(vii) with the list length $L_i$, which is $O(s(N+1)^{2})\,m^{\abs{U_i}+r_i+\max_{j}r_j}$, where $j$ runs over the nodes with $U_j\subseteq U_i$.
There are $m^{\abs{G_i}}$ labels $g$, and with the lists of Step~1 this gives $\poly(N,d)\,m^{\alpha}$ for every node.
The data for all labels on all of $E$ are never formed.

Step 3: projections and the annihilator.
For $i\in[s]$ define $Q_i$ on $V_{[d]}$ fiber by fiber: $(Q_iT)(\cdot,e)=Q_i(e)\,T(\cdot,e)$ for every label $e$ on $E$.
These maps are idempotent and commute with each other, because they do so on every fiber.
For a term $a$ let $Q_{S_a}=\prod_{i\in S_a}Q_i$.
By Step~2, $Q_{S_a}H_a=H_a$, and the maps $Q_{S_a}$ commute.
By \cref{app:PH2:annihilator}, $F=0$ as soon as $Q_{S_a}F=0$ for every $a$.
The guard sets of different nodes need not be disjoint, nested or equal for this argument.

Step 4: subset tests.
Let $S$ be one of the sets $S_a$, let $\mathcal M=\mathcal M(S)$, and let $Y$ be the set of groups outside the sets $U_i$ with $i\in\mathcal M$.
The sets $U_i$, $i\in\mathcal M$, are pairwise disjoint and contain no guard group, so $E\subseteq Y$.
For a label $y$ on $Y$ let $e=y|_E$.
By \cref{app:PH2:joint}, applied to the run of the repair at $e$, we have $Q_S(e)F(\cdot,e)=0$ if the numbers
\begin{equation}\label{eq:PH2:guarded-probe}
\Bigl(\bigotimes_{i\in\mathcal M}\phi_{i,x_i}(e)\otimes e_{y}^{*}\Bigr)(F)
\end{equation}
vanish for all tuples $(x_i)_{i\in\mathcal M}$ with $x_i\in I_{i,S}(e)$.
Here $\phi_{i,x}(e)$ is the form of \cref{app:PH2:repair}(v) for the node $i$ in the run at $e$, and $I_{i,S}(e)$ is the set of the $x\in I_i(e|_{G_i})$ such that $x_{U_j}\in I_j(e|_{G_j})$ for every $j\in S$ with $U_j\subsetneq U_i$.
All the guard labels that these data need are parts of $e$, and $e$ is part of $y$.
The test computes the numbers \eqref{eq:PH2:guarded-probe} for all $y$ and all tuples, and it expands the forms on the fly from the stored formulas.
If one of them is nonzero, one of the coefficients of $F$ that it uses is nonzero, and its coordinate is returned.
If all of them vanish, for all the sets $S_a$, then $Q_{S_a}F=0$ for every $a$, and $F=0$ by Step~3.

Step 5: the cost of the subset tests.
The nodes inside distinct maximal nodes are distinct, so the numbers $s_i$ of nodes inside the maximal nodes $i\in\mathcal M$ add up to at most $s$.
By \cref{app:PH2:repair}(ii) the number of tuples is at most
\[
\prod_{i\in\mathcal M}2^{s_i-1}L_i\le(N+2)^{O(s)}\,m^{\sum_{i\in\mathcal M}r_i},
\]
and by \cref{app:PH2:repair}(v) the forms of one tuple involve together at most
\[
\prod_{i\in\mathcal M}\ \prod_{j:\ U_j\subseteq U_i}(L_j+1)\le(N+1)^{s}\,m^{\sum_{i\in\mathcal M}R_i}
\]
coefficients of $F$.
There are $m^{d-\sum_{i\in\mathcal M}\abs{U_i}}$ labels $y$, and each coefficient costs $O(Nd)$.
So the subset test for $S=S_a$ costs $(N+2)^{O(s)}\poly(d)\,m^{e(S_a)}$ with
\[
e(S_a)=d-\sum_{i\in\mathcal M(S_a)}\bigl(\abs{U_i}-r_i-R_i\bigr)\le d-\beta .
\]
There are at most $\min(N,2^{s})$ subset tests.
Together with the reading of the input and with Steps~1 and~2, this is \eqref{eq:PH2:guarded-cost}.
No tensor on $[d]$ is transformed, and no table indexed by all labels on $E$ is formed.
\end{proof}

\begin{remark}\label{app:PH2:guarded-lists}
The proof uses the hypothesis \eqref{eq:PH2:guarded-hyp} only to obtain the lists of Step~1.
\Cref{app:PH2:guarded} therefore remains true if, for every node $i$, every label $g$ on $E_i$ and every term $a$ with $i\in S_a$, an explicit list of at most $m^{r_i}$ tables on $U_i$ is supplied whose span contains all columns of the slice $H_a(\cdot,g)$ across the cut between $U_i$ and the other groups of $[d]\setminus E_i$, provided these lists are constructed within the cost $\poly(N,d)\,m^{\abs{E_i}+\abs{U_i}+r_i}$.
Such lists may come from ranks that are lower than the bound of \eqref{eq:PH2:guarded-hyp}.
\end{remark}

\begin{remark}\label{app:PH2:guarded-cases}
We explain how \cref{app:PH2:guarded} relates to the earlier tests.

Firstly, with zero budgets a term may use the node $i$ whenever it has a block $B$ with $U_i\subseteq B\subseteq U_i\cup E_i$.
Indeed this block contributes $\min\{\abs{U_i},0\}=0$ to \eqref{eq:PH2:guarded-hyp}, and every other block is disjoint from $U_i$ and contributes zero as well.
The case $B=U_i$, in which the guard groups are not used by the term, is included.
A term may use several such nodes whose mutable parts are disjoint, and then their sizes add up in $\beta$.
The guard sets of distinct nodes may overlap freely, as long as the blocks of each term form a partition.

Secondly, for $E=\varnothing$ and sets $S_a$ with one element, \cref{app:PH2:guarded} is \cref{app:PH2:budget}.
If in addition all budgets are zero and the nodes are blocks of the terms, it is \cref{app:PH2:laminar}(i).

Thirdly, for pairwise disjoint mutable parts the theorem is a version of \cref{app:PH2:conditioned} in which each scope is conditioned only on its own guard groups.
Its preprocessing is charged $m^{\abs{E_i}}$ for the node $i$ and not $m^{\abs E}$, and the deficits are accounted for through the budgets $r_i$.
\end{remark}

\begin{example}\label{app:PH2:ex-guarded}
Let $d$ be divisible by $8$.
Take mutable parts $U_1\subsetneq U_2$ with $\abs{U_1}=d/4$ and $\abs{U_2}=d/2$, and disjoint guard sets $E_1,E_2$ of size $d/8$ outside $U_2$, with $E=E_1\cup E_2$.
The sets $P_1=U_1\cup E_1$ and $P_2=U_2\cup E_2$ cross: they meet in $U_1$, and neither contains the other.
Let the input consist of products that have $P_1$ or $P_2$ as a block, with all other blocks arbitrary of size at most $h$.
By the first part of \cref{app:PH2:guarded-cases} a term with the block $P_i$ may use the node $i$ with $r_i=0$.
Here $G_1=E_1$ and $G_2=E_1\cup E_2$, so
\[
\alpha=\max\Bigl(\frac d4+\frac d8,\ \frac d2+\frac d4\Bigr)=\frac{3d}4,\qquad\beta=\min\Bigl(\frac d4,\ \frac d2\Bigr)=\frac d4 ,
\]
and \cref{app:PH2:guarded} gives a zero test with witness of cost $(N+2)^{O(1)}\poly(d)\,(m^{h}+m^{3d/4})$.
The original scopes $P_1$ and $P_2$ do not form a laminar family, while their mutable parts are nested and not disjoint.
\end{example}

\Cref{app:PH2:guarded} still needs a supplied family of nodes, and for an arbitrary family of balanced cuts there need not be a laminar family of mutable parts with small guard sets and with enough cumulative saving for every term.
None of the tests of \cref{app:PH2:scopes} decides arbitrary admissible inputs.

\subsubsection{Elimination of exceptional cuts}\label{app:PH2:exceptional}

The tests for small-scope mass of \cref{sec:src:10.6} need, in every term, a fixed fraction of the groups in small blocks.
Here every supplied term may fail this condition.
We fix a set $A$ of groups and its complement $B$.
Some terms, which we call exceptional, have low rank across the cut $A\mid B$, in the sense of the rank exponent \eqref{eq:PH2:deficit}.
They may have any partitions and any factors otherwise.
The other terms are only required to have small-scope mass after their blocks have been cut down to $A$.
The exceptional terms are removed by interpolation.
Their sum, as a function of the labels on $B$, lies in a space of small dimension.
We take pivots for this space among the labels on $B$ and check that $F$ vanishes at these pivots, which is a check of actual coefficients of the input.
If it does, the exceptional part at any label on $B$ is determined by the other terms at the pivots.
Then every slice of $F$ at a label on $B$ is a sum of products that come from the other terms alone.
They are restricted to $A$, where they have small-scope mass, and a test for small-scope mass finishes.
In the second theorem the elimination is repeated along a sequence of cuts.
Each cut is only required to separate the exceptional terms of its class after the groups of the earlier cuts have been fixed.
The pivots are labels on $B$, so they index columns of the input when it is flattened across the cut; these are the pivot columns of the input in \cref{tab:S15a:regimes}.
The slices of the supplied tables at stored labels, which the algorithms keep instead of new tables, are the stored slices of the table.

In this part the coefficient field is $\F_p$ for a fixed prime $p$, as in \cref{sec:src:10.6}, and costs are counted as there.
For a term $H_t$ and a label $y$ on a set $Y$ of groups, the slice $H_t(\cdot,y)$ is a partition product on $[d]\setminus Y$.
Its factor on a nonempty set $J\setminus Y$, for a block $J\in\pi_t$, is the slice of the supplied table $f_{t,J}$ at the labels of $y$ on $J\cap Y$.
The blocks $J\subseteq Y$ give scalars, which we multiply into one of the other factors.
An entry of such a slice is an entry of a supplied table, and it is looked up without scanning the table.

\begin{lemma}\label{app:PH2:interpolate}
Let $A$ and $B$ be disjoint sets of groups, and let $X$ be a sum of $n$ partition products on $A\cup B$ over a field $k$, whose factor entries can be looked up with $O(1)$ operations.
Suppose that every one of these products has a partition $\pi$ with
\[
\sum_{J\in\pi}\min\{\abs{J\cap A},\,\abs{J\cap B}\}\le r .
\]
Then with $O\bigl(n\,\abs{A\cup B}\,m^{\abs B+r}+n^{2}m^{\abs B+2r}\bigr)$ operations one finds labels $v_1,\dots,v_L$ on $B$, with $L\le nm^{r}$, and tables $\lambda_1,\dots,\lambda_L$ on $B$ with $\lambda_j(v_{j'})=1$ for $j=j'$ and $\lambda_j(v_{j'})=0$ otherwise, such that
\begin{equation}\label{eq:PH2:interp-identity}
X(u,v)=\sum_{j=1}^{L}\lambda_j(v)\,X(u,v_j)
\end{equation}
for all labels $u$ on $A$ and $v$ on $B$.
Moreover, let $Y$ be any tensor on $A\cup B$ such that $X+Y$ vanishes at all coordinates $(u,v_j)$.
Then
\begin{equation}\label{eq:PH2:interp-corrected}
(X+Y)(u,v)=Y(u,v)-\sum_{j=1}^{L}\lambda_j(v)\,Y(u,v_j)
\end{equation}
for all $u$ and $v$.
\end{lemma}

\begin{proof}
For each of the $n$ products we form its short list at $B$, by \cref{app:PH2:short-list} with $U=A\cup B$ and $P=B$.
It has at most $m^{r}$ tables on $B$, and every slice of the product at a label on $A$ is a combination of them.
So for every label $u$ on $A$ the table $X(u,\cdot)$ on $B$ lies in the span of the union $\Lambda$ of these lists, which has at most $nm^{r}$ members.
Writing out $\Lambda$ costs $O(n\,\abs{A\cup B}\,m^{\abs B+r})$ operations.
We apply \cref{app:PH2:interp} to $\Lambda$ in $k^{[m]^B}$, which costs $O(m^{\abs B}(nm^{r})^{2})$ operations.
It gives pivots $v_1,\dots,v_L$, with $L$ the dimension of the span of $\Lambda$, and the interpolation basis, which we call $\lambda_1,\dots,\lambda_L$.
By \cref{app:PH2:interp}(ii), $X(u,\cdot)=\sum_jX(u,v_j)\,\lambda_j$, which is \eqref{eq:PH2:interp-identity}.
If $X+Y$ vanishes at the coordinates $(u,v_j)$, then $X(u,v_j)=-Y(u,v_j)$.
Substituting this into \eqref{eq:PH2:interp-identity} and adding $Y(u,v)$ gives \eqref{eq:PH2:interp-corrected}.
\end{proof}

The identity \eqref{eq:PH2:interp-corrected} is exact, and it assumes nothing about the rank of $Y$.
If $X$ is a sum of products, the right-hand side of \eqref{eq:PH2:interp-corrected} no longer contains it.

\paragraph{One exceptional cut.}
The first theorem reduces the zero test to the slices at the labels on $B$.

\begin{theorem}\label{app:PH2:one-cut}
Fix a prime $p$ and constants $0<\eta<1$, $0<\delta<1$ and $0<\sigma<1/2$.
Let $F=\sum_{t=1}^{N}H_t$ be a sum of partition products on $d$ groups of alphabet $[m]$, $m\ge2$, with explicit factor tables over $\F_p$ and with all blocks of size at most $h\le(1-\eta)d$.
Let $A$ be a supplied set of $a$ groups with $\sigma d\le a\le(1-\sigma)d$, put $B=[d]\setminus A$ and $z=d-a$, and let the terms be divided into two supplied classes $\mathcal E$ and $\mathcal G$.
Let $r\ge0$ and $b\ge1$ be integers with $b\le(1-\delta/2)a$, and assume the following.
\begin{enumerate}[label=(\alph*)]
\item Every term $t\in\mathcal E$ satisfies $\sum_{J\in\pi_t}\min\{\abs{J\cap A},\,\abs{J\cap B}\}\le r$.
\item For every term $t\in\mathcal G$, the nonempty sets $J\cap A$ with $J\in\pi_t$ and $\abs{J\cap A}\le b$ cover at least $\delta a$ groups of $A$.
\end{enumerate}
Then there is a deterministic algorithm which, with
\begin{equation}\label{eq:PH2:one-cut-prep}
\poly(N,d)\bigl(m^{h}+m^{z+2r}+m^{a+r}\bigr)
\end{equation}
operations, either returns a coordinate $u$ with $F[u]\neq0$, or computes labels $v_1,\dots,v_L$ on $B$ and tables $\lambda_1,\dots,\lambda_L$ on $B$, with $L\le Nm^{r}$, from which the following sums $\widetilde F_v$ are obtained.
For every label $v$ on $B$, $\widetilde F_v$ is a sum of at most $N'=N(1+Nm^{r})$ partition products on $A$ with explicit factor tables over $\F_p$, and:
\begin{enumerate}[label=(\roman*)]
\item $F(\cdot,v)=\widetilde F_v$;
\item the partition of every product of $\widetilde F_v$ is the partition of $A$ into the nonempty sets $J\cap A$, $J\in\pi_t$, for a term $t\in\mathcal G$;
\item every block of $\widetilde F_v$ has at most $(1-\delta/2)a$ groups, and in every product of $\widetilde F_v$ the blocks of size at most $b$ cover at least $\delta a$ groups;
\item $\widetilde F_v$ is formed with $\poly(N',d)\,m^{(1-\delta/2)a}$ operations, separately for each $v$.
\end{enumerate}
Consequently $F=0$ if and only if $\widetilde F_v=0$ for every label $v$ on $B$, and a coordinate $u$ on $A$ with $\widetilde F_v[u]\neq0$ gives the coordinate $(u,v)$ with $F[u,v]\neq0$.
\end{theorem}

Neither class is restricted by small-scope mass on the original partitions.
The exceptional terms need not share a factor or a partition, and $r=0$ means that their partitions respect the cut $A\mid B$.
By (ii), the number of distinct partitions in all the sums $\widetilde F_v$ is at most the number $K$ of distinct partitions $\pi_t$ with $t\in\mathcal G$.

\begin{proof}
Write $F_{\mathcal E}=\sum_{t\in\mathcal E}H_t$ and $F_{\mathcal G}=\sum_{t\in\mathcal G}H_t$.
The supplied tables are read once, at a cost of $O(Nd\,m^{h})$.

Step 1: interpolation of the exceptional part.
We apply \cref{app:PH2:interpolate} to $X=F_{\mathcal E}$, with at most $N$ products.
It gives pivots $v_1,\dots,v_L$ on $B$ with $L\le Nm^{r}$ and the tables $\lambda_j$, at a cost of $O(N^{2}d\,m^{z+2r})$ operations.

Step 2: the pivot test.
For every label $u$ on $A$ and every $j\le L$ we evaluate the coefficient $F[u,v_j]$ of the input from the product formula, with $O(Nd)$ operations each.
This costs $O(N^{2}d\,m^{a+r})$ operations.
If one of these coefficients is nonzero, the algorithm returns its coordinate.
Otherwise \cref{app:PH2:interpolate} with $X=F_{\mathcal E}$ and $Y=F_{\mathcal G}$ gives
\begin{equation}\label{eq:PH2:corrected-slice}
F(u,v)=F_{\mathcal G}(u,v)-\sum_{j=1}^{L}\lambda_j(v)\,F_{\mathcal G}(u,v_j)
\end{equation}
for all labels $u$ on $A$ and $v$ on $B$.
If $\mathcal E$ is empty, then $L=0$ and the sum is empty.
If $\mathcal G$ is empty, \eqref{eq:PH2:corrected-slice} says that $F=0$.

Step 3: the corrected slices.
For a label $v$ on $B$ let $\widetilde F_v$ be the sum of the products $H_t(\cdot,v)$ with $t\in\mathcal G$ and of the products $-\lambda_j(v)\,H_t(\cdot,v_j)$ with $t\in\mathcal G$ and $j\le L$, where products with the scalar zero are omitted.
These are slices at labels on $B$, so they are partition products on $A$, and the scalars from the blocks inside $B$ and the numbers $-\lambda_j(v)$ are multiplied into one factor of each product; here $a>0$.
There are at most $\abs{\mathcal G}(1+L)\le N'$ products, and (i) is \eqref{eq:PH2:corrected-slice}.

The partition of $H_t(\cdot,y)$ is the partition of $A$ into the nonempty sets $J\cap A$, whatever the label $y$ on $B$ is, which gives (ii).
By (b) the blocks of size at most $b$ of such a product cover at least $\delta a$ groups.
A block of size at most $b$ has at most $(1-\delta/2)a$ groups.
A larger block $J\cap A$ is disjoint from the blocks of size at most $b$ of the same product, so it has at most $(1-\delta)a$ groups.
This proves (iii).

A factor of $\widetilde F_v$ on a set $J\cap A$ is the slice of the supplied table $f_{t,J}$ at a label on $J\cap B$.
Its $m^{\abs{J\cap A}}$ entries are read from the supplied table at these labels, with an overhead polynomial in $d$ for the indices, and no supplied table is scanned for this.
A product has at most $d$ factors, and all its blocks have at most $(1-\delta/2)a$ groups.
This proves (iv).
The slices at the pivots $v_j$ may be formed once and kept.

Step 4: conclusion.
If the pivot test has found no witness, then by (i) the tensor $F$ is zero exactly when all the sums $\widetilde F_v$ are zero, and a nonzero coefficient of $\widetilde F_v$ at $u$ is the coefficient of $F$ at $(u,v)$.
Steps~1 and~2 and the reading of the input cost \eqref{eq:PH2:one-cut-prep}.
\end{proof}

The theorem leaves one zero test with witness to be done for each of the $m^{z}$ sums $\widetilde F_v$.
They are inputs on the $a$ groups of $A$ that satisfy the hypotheses of the tests for small-scope mass of \cref{sec:src:10.6}, with the admissibility margin $\delta/2$ in place of $\eta$.
For a fixed threshold $b$ we use \cref{loc:S15b:fixed-threshold}.
It has exactly these hypotheses, and it imposes no condition on the number of terms, which matters here because the sums $\widetilde F_v$ have $N(1+Nm^{r})$ terms.
For a threshold $b$ that grows with $d$ we use \cref{src:10.6:thm1}, which allows a growing threshold.
It needs in addition that $b\log_2(K+2)$ is at most a small multiple of $a$, where $K$ bounds the number of distinct partitions.

\begin{corollary}\label{app:PH2:one-cut-terminal}
In the situation of \cref{app:PH2:one-cut}, let $K$ be the number of distinct partitions $\pi_t$ with $t\in\mathcal G$.
\begin{enumerate}[label=(\roman*)]
\item There are constants $c_*,C_*,\epsilon>0$ depending only on $p,\eta,\sigma,\delta$ with the following property.
If $b\log_2(K+2)\le c_*d$ and $(1+b)\,r\le c_*d$, there is a deterministic zero test with witness for $F$ of time
\[
(N+2)^{C_*(1+b)}\,\poly(d,\log(2m))\,m^{(1-\epsilon)d}.
\]
If moreover $b\bigl(\log_2(N+2)+r\log_2(2m)\bigr)\le c_*d$, the time is $(N+2)^{C_*}\poly(d,\log(2m))\,m^{(1-\epsilon)d}$.
\item For every fixed integer $b\ge1$ there are constants $c_b,C_b,\epsilon_b>0$ depending only on $p,\eta,\sigma,\delta,b$ such that, if $r\le c_bd$, there is a deterministic zero test with witness for $F$ of time
\[
(N+2)^{C_b}\,\poly(d,\log(2m))\,m^{(1-\epsilon_b)d} .
\]
No condition on $N$ or on $K$ is imposed.
\end{enumerate}
\end{corollary}

In (i) the term exponent is $O(1+b)$, which is sublinear when $b=o(d)$, and the alphabet saving is fixed for every $m\ge2$.
In (ii) the term exponent is a constant.

\begin{proof}
We run the algorithm of \cref{app:PH2:one-cut}.
If it does not return a witness, we apply a test for small-scope mass to every sum $\widetilde F_v$, after forming it by \cref{app:PH2:one-cut}(iv), and return $(u,v)$ if the test of $\widetilde F_v$ returns $u$.
A sum without products is zero and needs no test.
By \cref{app:PH2:one-cut}(ii) and (iii), $\widetilde F_v$ is an input on $a$ groups over $\F_p$ with at most $N'$ products and at most $K$ distinct partitions, in which every block has at most $(1-\delta/2)a$ groups and in every product the blocks of size at most $b$ cover at least $\delta a$ groups.
These are the hypotheses of \cref{src:10.6:thm1} and of \cref{loc:S15b:fixed-threshold} on $a$ groups, with the constants $p$, $\delta/2$ and $\delta$ in place of $p$, $\eta$ and $\delta$.
We use repeatedly that
\begin{equation}\label{eq:PH2:Nprime}
N'+2\le(N+2)^{2}m^{r},
\end{equation}
which holds because $(N+2)^{2}m^{r}\ge N^{2}m^{r}+N+2$.
We also use $\sigma d\le a$ and $z\le(1-\sigma)d$.

(i) Let $c'>0$ be the constant of \cref{src:10.6:thm1}(i) for the parameters $p,\delta/2,\delta$.
The proof of that part shows that the term exponent is $O(1+b)$ as soon as $b\log_2(K+2)\le c'a$, and this holds if $c_*\le c'\sigma$.
So every sum $\widetilde F_v$ is tested in time $(N'+2)^{C_1(1+b)}\poly(d,\log(2m))\,m^{(1-\epsilon')a}$, with constants $C_1,\epsilon'>0$ that depend only on $p$ and $\delta$.
By \eqref{eq:PH2:Nprime} this is at most $(N+2)^{2C_1(1+b)}\poly(d,\log(2m))\,m^{(1-\epsilon')a+C_1(1+b)r}$.
Multiplying by the $m^{z}$ labels $v$, the exponent of $m$ is
\[
d-\epsilon'a+C_1(1+b)\,r\le d-\epsilon'\sigma d+C_1c_*d\le(1-\epsilon'\sigma/2)\,d
\]
if $c_*\le\epsilon'\sigma/(2C_1)$.
Forming the sums costs $m^{z}\poly(N',d)\,m^{(1-\delta/2)a}$ by \cref{app:PH2:one-cut}(iv), which is at most $\poly(N,d)\,m^{d-\delta\sigma d/2+C_2r}$ by \eqref{eq:PH2:Nprime}, for an absolute constant $C_2$.
This is at most $\poly(N,d)\,m^{(1-\delta\sigma/4)d}$ if $c_*\le\delta\sigma/(4C_2)$.
In \eqref{eq:PH2:one-cut-prep}, $m^{h}\le m^{(1-\eta)d}$, and $m^{z+2r}$ and $m^{a+r}$ are at most $m^{(1-\sigma/2)d}$ if $c_*\le\sigma/4$, because $r\le c_*d$.
So the total time has the stated form with $\epsilon=\min(\eta,\sigma/2,\epsilon'\sigma/2,\delta\sigma/4)$ and a suitable $C_*$.

For the second statement let $c''>0$ be the constant of \cref{src:10.6:thm1}(ii) for the parameters $p,\delta/2,\delta$.
By \eqref{eq:PH2:Nprime}, $b\log_2(N'+2)\le2b\bigl(\log_2(N+2)+r\log_2(2m)\bigr)\le2c_*d\le c''a$ if $c_*\le c''\sigma/2$.
Then every sum $\widetilde F_v$ is tested in time $(N'+2)^{C_3}\poly(d,\log(2m))\,m^{(1-\epsilon')a}$, and by \eqref{eq:PH2:Nprime} the factor $(N'+2)^{C_3}$ is at most $(N+2)^{2C_3}m^{C_3r}$.
The loss $C_3r\le C_3c_*d$ in the exponent of $m$ is absorbed as before, after decreasing $c_*$.

(ii) \Cref{loc:S15b:fixed-threshold} with the parameters $p,\delta/2,\delta,b$ tests every sum $\widetilde F_v$ in time
\[
(N'+2)^{C_4}\poly(d,\log(2m))\,m^{(1-\epsilon_4)a},
\]
where $C_4$ and $\epsilon_4>0$ depend only on $p,\delta,b$.
By \eqref{eq:PH2:Nprime} the total over the $m^{z}$ labels is at most $(N+2)^{2C_4}\poly(d,\log(2m))\,m^{d-\epsilon_4\sigma d+C_4r}$.
With $r\le c_bd$ and $c_b$ small, this term, the formation of the sums and \eqref{eq:PH2:one-cut-prep} are bounded as in (i).
\end{proof}

\begin{remark}\label{app:PH2:one-cut-other}
Any other zero test with witness for sums with small-scope mass can be used at the end in the same way.
The cost is then \eqref{eq:PH2:one-cut-prep}, plus $m^{z}$ times the sum of $\poly(N',d)\,m^{(1-\delta/2)a}$ and of the cost of that test on one sum $\widetilde F_v$.
With the earlier test for eligible blocks, \cref{app:PF:eligible}, whose term exponent is $O_{p,\delta}(b^{2}\log(2m))$ and which needs no condition on the number of partitions, the cost becomes
\[
\poly(N,d)\bigl(m^{h}+m^{z+2r}+m^{a+r}\bigr)+(N+2)^{O_{p,\delta}(b^{2}\log(2m))}\poly_{p,\delta}(d)\,m^{d-\delta a/4+O_{p,\delta}(b^{2}r\log(2m))},
\]
because that test saves $\delta a/4$ in the exponent on inputs on $a$ groups with the admissibility margin $\delta/2$.
In this form the reduction has a fixed saving whenever $b^{2}r\log(2m)$ is at most a small multiple of $d$, and a sublinear term exponent whenever $b^{2}\log(2m)=o(d)$, for every number of partitions.
If $b^{2}\bigl(\log(N+2)+r\log(2m)\bigr)$ is at most a small multiple of $d$, the term exponent of that test on the sums $\widetilde F_v$ is a constant, and so is the term exponent of the whole algorithm.
\end{remark}

\begin{example}\label{app:PH2:ex-one-cut}
Let $d$ be even, let $a=z=d/2$, and let $b$ divide $a$.
Let $\mathcal E$ consist of any number of products along the cut $A\mid B$, so that $r=0$.
A term of $\mathcal G$ is formed as follows: partition $A$ into sets of size $b$, partition $B$ into sets of size $b$, match the two collections, and take the union of each matched pair as a block of size $2b$.
The partitions, the matchings and the factor tables may differ from term to term.
No term of the input has a block of size at most $b$, so the hypothesis of the tests for small-scope mass fails for every term of $F$.
Every block of a term of $\mathcal G$ meets $A$ in $b$ groups, so hypothesis (b) holds with any $\delta<1$.
For a fixed $b$, \cref{app:PH2:one-cut-terminal}(ii) gives a zero test with witness with a constant term exponent and a fixed saving, for any number of terms.
For a growing $b=o(d)$, \cref{app:PH2:one-cut-terminal}(i) gives a fixed saving with the term exponent $O(1+b)$, provided the number $K$ of distinct partitions used in $\mathcal G$ satisfies $b\log_2(K+2)\le c_*d$.
Further blocks may be added to the terms of $\mathcal G$ as long as hypothesis (b) still holds, and the exceptional class may contain products along any partitions with crossing budget at most $r$.
\end{example}

\Cref{app:PH2:one-cut} gives no way of choosing the set $A$.
An arbitrary family of balanced cuts may have both large intersections with every such set $A$ and large crossing budgets.

\paragraph{Several induced exceptional cuts.}
The elimination can be repeated.
We fix the groups of a first set $B_1$ and eliminate a first class of exceptional terms, then fix the groups of $B_2$ in every branch and eliminate a second class, and so on.
A term of the class $i$ has to have low rank across the cut between $B_i$ and the groups that are still free, only after the groups of $B_1,\dots,B_{i-1}$ have been fixed.
It may cross the earlier sets in any way.
The terms that remain in a branch are no longer slices of the original terms at the labels of the branch, because the interpolation brings in slices at pivot labels.
We keep them as descriptors: an original term, a scalar and a stored label on the fixed groups.
The coefficient of the branch is the sum of the described products, although an individual described product need not equal a slice of the input at the labels of the branch.
No projection of the full tensor is used, and the exceptional classes need not be compatible with each other.

\begin{theorem}\label{app:PH2:sequential}
Fix a prime $p$ and constants $0<\eta,\sigma,\delta<1$.
Let $F=\sum_{t=1}^{N}H_t$ be a sum of partition products on $d$ groups of alphabet $[m]$, $m\ge2$, with explicit factor tables over $\F_p$ and with all blocks of size at most $h\le(1-\eta)d$.
Let a partition of $[d]$ into sets $B_1,\dots,B_s,A$ be supplied, in this order, with every part of size at least $\sigma d$.
Put $U_0=[d]$, $U_i=U_{i-1}\setminus B_i$ for $1\le i\le s$, so that $U_s=A$, and $a=\abs A$.
Let every term be assigned to one of the classes $\mathcal E_1,\dots,\mathcal E_s,\mathcal G$, and let $r_1,\dots,r_s\ge0$ and $b\ge1$ be integers with $b\le(1-\delta/2)a$.
Assume the following.
\begin{enumerate}[label=(\alph*)]
\item Every term $t\in\mathcal E_i$ satisfies $\sum_{J\in\pi_t}\min\{\abs{J\cap B_i},\,\abs{J\cap U_i}\}\le r_i$.
\item For every term $t\in\mathcal G$, the nonempty sets $J\cap A$ with $J\in\pi_t$ and $\abs{J\cap A}\le b$ cover at least $\delta a$ groups of $A$.
\end{enumerate}
Define $M_0=N$, $M_i=M_{i-1}(1+M_{i-1}m^{r_i})$ for $1\le i\le s$, and $R_s=\sum_{i=1}^{s}2^{s-i}r_i$.
Then $s<1/\sigma$ and
\begin{equation}\label{eq:PH2:Ms}
\log(M_s+2)\le2^{s}\log(N+2)+R_s\log m .
\end{equation}
There is a deterministic algorithm which, with
\begin{equation}\label{eq:PH2:sequential-prep}
\poly(N,d)\,m^{h}+\sum_{i=1}^{s}\poly(M_{i-1},d)\bigl(m^{d-\abs{U_i}+2r_i}+m^{d-\abs{B_i}+r_i}\bigr)
\end{equation}
operations, where the polynomials have absolute exponents, either returns a coordinate $u$ with $F[u]\neq0$, or produces one after another, for every label $x$ on $[d]\setminus A$, a sum $\widetilde F_x$ of at most $M_s$ partition products on $A$ with explicit factor tables over $\F_p$, such that:
\begin{enumerate}[label=(\roman*)]
\item $F(x,\cdot)=\widetilde F_x$;
\item the partition of every product of $\widetilde F_x$ is the partition of $A$ into the nonempty sets $J\cap A$, $J\in\pi_t$, for a term $t\in\mathcal G$;
\item every block of $\widetilde F_x$ has at most $(1-\delta/2)a$ groups, and in every product of $\widetilde F_x$ the blocks of size at most $b$ cover at least $\delta a$ groups;
\item $\widetilde F_x$ is formed with $\poly(M_s,d)\,m^{(1-\delta/2)a}$ operations, separately for each $x$.
\end{enumerate}
Consequently $F=0$ if and only if $\widetilde F_x=0$ for every label $x$ on $[d]\setminus A$, and a coordinate $u$ on $A$ with $\widetilde F_x[u]\neq0$ gives the coordinate $(x,u)$ with $F[x,u]\neq0$.
\end{theorem}

No condition is imposed on the intersections of a term of $\mathcal E_i$ with the earlier sets $B_1,\dots,B_{i-1}$, and there is no rank condition on the class $\mathcal G$.
Each class may contain any number of terms, with different partitions.
For $s=1$ the theorem is \cref{app:PH2:one-cut}, with $B_1=B$ and $M_1=N(1+Nm^{r_1})$.

\begin{proof}
The bound $s<1/\sigma$ holds because the $s+1$ parts have at least $\sigma d$ groups each.
For \eqref{eq:PH2:Ms} we note that $M_i+2\le(M_{i-1}+2)^{2}m^{r_i}$, since $(M+2)^{2}m^{r}\ge M^{2}m^{r}+M+2$.
Hence $\log(M_i+2)\le2\log(M_{i-1}+2)+r_i\log m$, and induction on $i$ gives $\log(M_i+2)\le2^{i}\log(N+2)+\sum_{j\le i}2^{i-j}r_j\log m$.

Step 1: descriptors.
The supplied tables are read once and kept for lookups, at a cost of $O(Nd\,m^{h})$.
Let $0\le i\le s$.
A descriptor at level $i$ is a triple $(t,\kappa,y)$ of a term index $t$, a nonzero scalar $\kappa\in\F_p$ and a label $y$ on $[d]\setminus U_i$.
It describes the tensor $\kappa\,H_t(y,\cdot)$ on $U_i$, which is a partition product on $U_i$ whose factors are slices of the supplied tables at labels of $y$, as explained at the beginning of \cref{app:PH2:exceptional}.
A coefficient of a described product is computed with $O(d)$ lookups and operations.
A branch at stage $i$, for $1\le i\le s+1$, is a label $x$ on $[d]\setminus U_{i-1}$ together with a list $\mathcal D_x$ of at most $M_{i-1}$ descriptors at level $i-1$, all of whose term indices lie in $\mathcal E_i\cup\dots\cup\mathcal E_s\cup\mathcal G$.
The stored labels $y$ need not be equal to $x$.
The invariant of a branch is
\begin{equation}\label{eq:PH2:branch-invariant}
F(x,\cdot)=\sum_{(t,\kappa,y)\in\mathcal D_x}\kappa\,H_t(y,\cdot)\qquad\text{as tensors on }U_{i-1},
\end{equation}
provided all pivot checks made so far have found only zeros.
The algorithm starts with one branch at stage $1$: the empty label, with the descriptors $(t,1,\varnothing)$ for all terms.
Its invariant holds because $H_t(\varnothing,\cdot)=H_t$.
The branches are processed one after the other, depth first.

Step 2: one stage in one branch.
Let $1\le i\le s$ and let $x$ be a branch at stage $i$.
Let $X$ be the sum of the products described by the descriptors with a term index in $\mathcal E_i$, and $Y$ the sum of the others.
Both are tensors on $U_{i-1}=B_i\cup U_i$.
A product $\kappa H_t(y,\cdot)$ with $t\in\mathcal E_i$ has the blocks $J\cap U_{i-1}$, and these have the same intersections with $B_i$ and with $U_i$ as the blocks $J$.
By (a) the product satisfies the hypothesis of \cref{app:PH2:interpolate} for the sets $U_i$ and $B_i$ in place of $A$ and $B$, with the budget $r_i$, whatever the stored label $y$ is.
\Cref{app:PH2:interpolate} gives pivots $v_1,\dots,v_L$ on $B_i$ with $L\le M_{i-1}m^{r_i}$ and tables $\lambda_j$ on $B_i$.
For every label $u$ on $U_i$ and every $j$ the algorithm computes $(X+Y)(v_j,u)$, which by \eqref{eq:PH2:branch-invariant} is the coefficient $F[x,v_j,u]$ of the input.
If one of these values is nonzero, it returns the coordinate $(x,v_j,u)$.
Otherwise \eqref{eq:PH2:interp-corrected} gives, for every label $v$ on $B_i$,
\begin{equation}\label{eq:PH2:branch-step}
F(x,v,\cdot)=Y(v,\cdot)-\sum_{j=1}^{L}\lambda_j(v)\,Y(v_j,\cdot)\qquad\text{as tensors on }U_i .
\end{equation}
For every label $v$ on $B_i$ the algorithm creates the branch $(x,v)$ at stage $i+1$.
Its list consists of the descriptors $(t,\kappa,(y,v))$ and $(t,-\lambda_j(v)\kappa,(y,v_j))$, for every descriptor $(t,\kappa,y)$ of $\mathcal D_x$ with $t\notin\mathcal E_i$ and every $j\le L$, where those with the scalar zero are omitted.
By \eqref{eq:PH2:branch-step} the branch $(x,v)$ satisfies \eqref{eq:PH2:branch-invariant}.
Its list has at most $M_{i-1}(1+L)\le M_{i-1}(1+M_{i-1}m^{r_i})=M_i$ descriptors.
The terms of $\mathcal E_i$ have been removed, and no term of $\mathcal E_1,\dots,\mathcal E_i$ is brought back by any later step.

Step 3: the final branches.
A branch $x$ at stage $s+1$ is a label on $[d]\setminus A$ whose descriptors all have term indices in $\mathcal G$.
Let $\widetilde F_x$ be the sum of the described products, with their factor tables formed from the supplied tables at the stored labels.
Then (i) is \eqref{eq:PH2:branch-invariant}.
A described product $\kappa H_t(y,\cdot)$ has the blocks $J\cap A$, whatever $y$ is, so (ii) holds, and (iii) follows from (b) as in the proof of \cref{app:PH2:one-cut}.
The factor tables of $\widetilde F_x$ have at most $m^{(1-\delta/2)a}$ entries each, which are read from the supplied tables, and there are at most $M_sd$ of them, which gives (iv).

If some pivot check returns a coordinate, it is a coordinate of the input with a nonzero coefficient.
If all pivot checks find only zeros, \eqref{eq:PH2:branch-invariant} holds for every final branch, so $F=0$ exactly when all $\widetilde F_x$ vanish, and a nonzero coefficient of $\widetilde F_x$ at $u$ is the coefficient of $F$ at $(x,u)$.

Step 4: the cost.
At stage $i$ there are at most $m^{d-\abs{U_{i-1}}}$ branches.
In one branch, \cref{app:PH2:interpolate} costs $\poly(M_{i-1},d)\,m^{\abs{B_i}+2r_i}$, where an entry of a described product is looked up through its descriptor.
The pivot checks cost $\poly(M_{i-1},d)\,m^{\abs{U_i}+r_i}$, since there are $m^{\abs{U_i}}L$ checks of $O(M_{i-1}d)$ operations each.
The lists of the children cost $\poly(M_{i-1},d)\,m^{\abs{B_i}+r_i}$, because there are $m^{\abs{B_i}}$ children with at most $M_i$ descriptors each, and a descriptor is written with $O(d)$ operations.
This count depends only on the number of descriptors, and not on how many different stored labels they carry.
Since $\abs{U_{i-1}}=\abs{B_i}+\abs{U_i}$, the stage $i$ costs $\poly(M_{i-1},d)\bigl(m^{d-\abs{U_i}+2r_i}+m^{d-\abs{B_i}+r_i}\bigr)$ in total.
No table on all of $U_{i-1}$ is formed in an intermediate branch.
Together with the reading of the input this is \eqref{eq:PH2:sequential-prep}.
\end{proof}

As for one cut, the theorem leaves one test for small-scope mass on $A$ for each of the $m^{d-a}$ final branches.

\begin{corollary}\label{app:PH2:sequential-terminal}
In the situation of \cref{app:PH2:sequential}, let $K$ be the number of distinct partitions $\pi_t$ with $t\in\mathcal G$.
\begin{enumerate}[label=(\roman*)]
\item There are constants $c_*,C_*,\epsilon>0$ depending only on $p,\eta,\sigma,\delta$ with the following property.
If $b\log_2(K+2)\le c_*d$ and $(1+b)R_s\le c_*d$, there is a deterministic zero test with witness for $F$ of time
\[
(N+2)^{C_*(1+b)}\,\poly(d,\log(2m))\,m^{(1-\epsilon)d}.
\]
If moreover $b\bigl(\log_2(N+2)+R_s\log_2(2m)\bigr)\le c_*d$, the time is $(N+2)^{C_*}\poly(d,\log(2m))\,m^{(1-\epsilon)d}$.
\item For every fixed integer $b\ge1$ there are constants $c_b,C_b,\epsilon_b>0$ depending only on $p,\eta,\sigma,\delta,b$ such that, if $R_s\le c_bd$, there is a deterministic zero test with witness for $F$ of time
\[
(N+2)^{C_b}\,\poly(d,\log(2m))\,m^{(1-\epsilon_b)d},
\]
without any condition on $N$ or on $K$.
\end{enumerate}
If all budgets $r_i$ are zero, then $R_s=0$ and the conditions on $R_s$ hold.
\end{corollary}

\begin{proof}
By \cref{app:PH2:sequential}, $s<1/\sigma$, so $2^{s}$ is bounded by a constant that depends only on $\sigma$.
By \eqref{eq:PH2:Ms}, $M_i+2\le(N+2)^{2^{s}}m^{R_s}$ for every $i\le s$.
In \eqref{eq:PH2:sequential-prep} we have $\abs{U_i}\ge a\ge\sigma d$ and $\abs{B_i}\ge\sigma d$, and $r_i\le R_s$.
So the stage $i$ costs at most $(N+2)^{O(2^{s})}\poly(d)\,m^{(1-\sigma)d+O(R_s)}$, which is at most $(N+2)^{O(1)}\poly(d)\,m^{(1-\sigma/2)d}$ when $R_s$ is at most a small multiple of $d$.

The final branches are treated as the sums $\widetilde F_v$ in the proof of \cref{app:PH2:one-cut-terminal}, with $M_s$ in place of $N'$ and $m^{d-a}$ final branches in place of $m^{z}$ labels.
By \cref{app:PH2:sequential}(ii) and (iii) each $\widetilde F_x$ satisfies the hypotheses of \cref{src:10.6:thm1} and of \cref{loc:S15b:fixed-threshold} on $a$ groups, with the constants $p,\delta/2,\delta$, at most $M_s$ products and at most $K$ distinct partitions.
In (i), \cref{src:10.6:thm1}(i) tests each final branch in time $(M_s+2)^{C_1(1+b)}\poly(d,\log(2m))\,m^{(1-\epsilon')a}$ when $b\log_2(K+2)\le c'a$, which holds if $c_*\le c'\sigma$.
This is at most $(N+2)^{C_12^{s}(1+b)}\poly(d,\log(2m))\,m^{(1-\epsilon')a+C_1(1+b)R_s}$.
Multiplied by $m^{d-a}$, the exponent of $m$ is at most $d-\epsilon'\sigma d+C_1c_*d\le(1-\epsilon'\sigma/2)d$ for $c_*\le\epsilon'\sigma/(2C_1)$.
The formation of the final sums costs $m^{d-a}\poly(M_s,d)\,m^{(1-\delta/2)a}\le(N+2)^{O(2^{s})}\poly(d)\,m^{d-\delta\sigma d/2+O(R_s)}$.
For the second statement of (i), \eqref{eq:PH2:Ms} gives $b\log_2(M_s+2)\le2^{s}b\bigl(\log_2(N+2)+R_s\log_2(2m)\bigr)\le2^{s}c_*d$, which is at most $c''a$ if $c_*\le2^{-1/\sigma}c''\sigma$; then \cref{src:10.6:thm1}(ii) gives the constant term exponent, and the factor $m^{O(R_s)}$ is absorbed as before.
In (ii), \cref{loc:S15b:fixed-threshold} tests each final branch in time $(M_s+2)^{C_4}\poly(d,\log(2m))\,m^{(1-\epsilon_4)a}$, which is at most $(N+2)^{C_42^{s}}\poly(d,\log(2m))\,m^{(1-\epsilon_4)a+C_4R_s}$.
In both parts the constants $c_*$ and $c_b$ are chosen small enough that all losses $O(R_s)$, $O((1+b)R_s)$ and $O(c_*d)$ in the exponent of $m$ are absorbed into a fixed saving.
\end{proof}

With the earlier test for eligible blocks of \cref{app:PF:eligible} at the end, as in \cref{app:PH2:one-cut-other}, the same reduction has the term exponent $O(2^{s}b^{2}\log(2m))$ and the exponent $d-\delta a/4+O(b^{2}R_s\log(2m))$ of $m$ in its last part, for every number of partitions.
Under the stronger condition that $b^{2}(2^{s}\log(N+2)+R_s\log(2m))$ is at most a small multiple of $d$, the term exponent of that test, and hence of the whole algorithm, is a constant.

\begin{example}\label{app:PH2:ex-sequential}
Let $d$ be divisible by $3$, and let $B_1$, $B_2$ and $A$ be the three parts of a partition of $[d]$ into sets of size $d/3$.
Let $\mathcal E_1$ consist of products along the cut $B_1\mid B_2\cup A$.
Let $\mathcal E_2$ consist of products along cuts with the two sides $B_2\cup S$ and $A\cup(B_1\setminus S)$, where $S\subseteq B_1$ is arbitrary and may differ from term to term.
All these blocks have at most $2d/3$ groups.
The cuts of $\mathcal E_2$ cross each other on $B_1$ in any way, and in general they cross the cut of $\mathcal E_1$.
For a term of $\mathcal E_2$ the block $B_2\cup S$ has no group in $U_2=A$ and the block $A\cup(B_1\setminus S)$ has no group in $B_2$, so $r_2=0$, whatever $S$ is; similarly $r_1=0$.
The rank exponent of the same term at $B_2$, with all other groups free, is $\min\{d/3,\abs S\}$, which is linear in $d$ when $S$ is.
So the second class has low rank only across the induced cut, after $B_1$ has been fixed.
For the class $\mathcal G$ take products whose blocks are formed by partitioning each of $A$, $B_1$ and $B_2$ into sets of size $b$ and taking the unions of matched triples, one set from each part.
These blocks have $3b$ groups, so no term of $\mathcal G$ has a block of size at most $b$, but every block meets $A$ in $b$ groups.
Thus \cref{app:PH2:sequential-terminal}(ii) applies for fixed $b$, and \cref{app:PH2:sequential-terminal}(i) applies for growing $b$ when the number of partitions in $\mathcal G$ satisfies its condition, in both cases with $R_s=0$.
\end{example}

\Cref{app:PH2:sequential} is an iterated elimination under a supplied order.
It does not construct a suitable order of cuts for an arbitrary family of admissible partitions.
An arbitrary family of balanced cuts need not have an order with a final region $A$ of linear size and bounded budgets.
So these results do not decide arbitrary admissible inputs either, and no consequence for lower bounds is drawn from them.

\section{Barriers for reencodings of the coefficients: complete proofs}\label{sec:app:PI}

In \cref{sec:src:11.6} we studied a plan for mixed-cut zero testing in which a linear map, fixed in advance, sends the coefficient array to an $A\times B$ matrix, so that every single product at every supplied cut becomes a matrix of small rank $R$.
For an arbitrary dense map we bounded the product $BR$ from below, and the bound shows that such a map cannot save more than a quarter of the exponent $d$.
\Cref{src:11.6:rem1} compares this bound with stronger bounds, of the form $m^{d-o(d)}$, for encodings that have more structure.
The opening of \cref{sec:src:11.7} refers to these rank barriers together with those of \cref{sec:src:11.6}.
This appendix states the stronger bounds and proves them.

The encodings we treat form four classes, and each class contains the one before it.
Firstly, when the alphabet is a power $m=q^L$ of a prime power $q$, an invertible linear map over $\F_q$ may mix the digits of all the labels before the digits are split into rows and columns.
Secondly, the labels may be sent to the cells of the matrix by an arbitrary bijection.
Thirdly, the encoding may be an invertible linear map of the coefficients whose matrix has few nonzero entries on average.
Fourthly, a map of the third class may receive a dense correction of small rank, and it may be preceded by an invertible operator on the coefficient space whose inverse is a sum of few products of operators across every supplied cut.
For each class we construct a single product at a supplied cut whose image has large rank, so that $BR$ is close to $m^d$.
These bounds are in \cref{app:PI:neardense}.
In \cref{sec:app:PI:menu} we show that one input defeats, at the same time, all the encodings of a list fixed in advance, when the encodings belong to the second or the third class.
\Cref{sec:app:PI:scope} compares the results with the bound for arbitrary dense maps proved in \cref{sec:src:11.6.2}, which we do not repeat, and it says what the barriers do not cover.

The first class is treated by an algebraic construction.
For the other three classes the proofs follow one plan.
We choose a Walsh half-cut across which most labels of every row and of every column of the matrix split their information evenly between the two sides of the cut.
Then we choose the two factors of a product at random, as the indicators of random sets of half-labels, and we find in the image of the product an induced matching of large size.
Such a matching is a square submatrix that is diagonal with nonzero diagonal entries, so its size bounds the rank from below.
The tools for this plan are collected in \cref{sec:app:PI:tools}.

We fix the setting for the whole appendix.
Let $d=2^h\ge2$ and $m\ge2$, and put $M=m^d$.
We index the $d$ groups by the vectors of $\F_2^h$ and we fix one order of the groups, for instance the lexicographic order.
A label is a tuple $x\in[m]^d$.
For a set $S$ of groups we write $x_S$ for the part of $x$ on $S$, and when $S$ is one side of a half-cut we call $x_S$ a half-label.
Over a field $k$ the coefficient space is $V=\bigotimes_iV_i$ with $V_i=k^m$, and $V_S=\bigotimes_{i\in S}V_i$ for a set $S$ of groups, as in \cref{sec:src:11.6.1}.
We identify a tensor $F\in V$ with its coefficient array $x\mapsto F(x)$.
For a nonzero $v\in\F_2^h$ the Walsh character $\chi_v(i)=(-1)^{v\cdot i}$ defines the Walsh half-cut $S_v\mid T_v$, where
\[
S_v=\{i:\ \chi_v(i)=+1\},\qquad T_v=S_v^{c} .
\]
Both sides contain $d/2$ groups.
There are $d-1$ Walsh half-cuts, and we call the set of all of them the full family.
A supplied family is a nonempty set $\mathcal K$ of $K$ Walsh half-cuts.

A single product at a cut $S\mid T$ of the groups is a tensor $f\otimes g$ with $f\in V_S$ and $g\in V_T$.
Its coefficient at $x$ is $f(x_S)g(x_T)$, and we call $f$ and $g$ its factors.
It is a partition product with the two blocks $S$ and $T$.
At a Walsh half-cut both blocks contain $d/2$ groups, so these products are legal terms of a mixed-cut input whenever scopes of half the groups are admissible.
A product of two $0/1$ tables is a single product whose factors take only the values $0$ and $1$.
For sets $Y_1\subseteq[m]^S$ and $Y_2\subseteq[m]^T$ we write $\one_{Y_1}\otimes\one_{Y_2}$ for the product of their indicators, which is the indicator of $Y_1\times Y_2$.

An encoding into a common matrix is a linear map $L\colon V\to k^{A\times B}$ with $1\le A\le B$.
In most of our results $L$ is an isomorphism, and then $AB=M$.
A bijection $\tau$ from $[m]^d$ onto the cells of the rectangle $[A]\times[B]$ defines such an isomorphism: it places the coefficient $F(x)$ in the cell $\tau(x)$.
We write $F_\tau$ for the resulting matrix, and we call it the reencoding of $F$ by $\tau$.
If a bijection is given onto a rectangle with more rows than columns, we transpose the rectangle, so that $A\le B$ always holds.
For a supplied family, let $R$ be the largest rank of $L(F)$ over the single products $F$ at the supplied cuts.
As in \cref{sec:src:11.6.2} we call $BR$ the common-cut rank budget of $L$.
An input that is a sum of $N$ such products is sent to a matrix of rank at most $NR$.
Apart from the size of the input tables, the cost of the rank tests of \cref{sec:src:10.5} on this matrix is governed by $NR$ times $A+B-1$, and $A+B-1<2B$.
Each theorem below exhibits one single product $F$ at a supplied cut for which $\rank L(F)$ is large.
This bounds $R$ from below.
It therefore also bounds from below every number that bounds the ranks of the images of all single products at the supplied cuts.

The coefficient array has $M=m^d$ entries.
As in \cref{src:11.6:rem1}, we call a lower bound $BR\ge m^{d-o(d)}$, as $d$ grows, near-dense.
A near-dense bound shows that the plan cannot save a fixed fraction of the exponent $d$: for a fixed $\epsilon>0$, a budget of at most $m^{(1-\epsilon)d}$ is impossible once $d$ is large.

\Cref{tab:PI:bounds} lists the bounds of this appendix, together with the bound of \cref{sec:src:11.6.2}.
In the table $\ell$ bounds the average number of nonzero entries in a column of the matrix of a sparse map, $s$ bounds the rank of a dense correction, and $r$ bounds the rank of the inverse of the preconditioner as an element of $\End(V_{S_v})\otimes\End(V_{T_v})$, at every supplied cut.
The theorems give the exact hypotheses.

\begin{table}[ht]
\centering
\begin{tabularx}{\textwidth}{@{}Xll@{}}
\toprule
Encoding and supplied cuts & Lower bound on $BR$ & Result\\
\midrule
invertible linear map of the digits, $m=q^L$; full family & $m^{d-d/(2\sqrt{d-1})}$ & \cref{app:PI:cor1}\\
bijection of the labels; full family & $m^{d-24\sqrt d-42}$ & \cref{app:PI:thm2}\\
invertible linear map with at most $\ell M$ nonzero entries; full family & $\ell^{-4}m^{d-24\sqrt d-64}$ & \cref{app:PI:thm3}\\
$(L+D)G$ with $L$ as in the row above; $K$ cuts & $M\min\bigl\{\frac{\rho}{4r},\frac{\rho^2}{66^2(s+1)^2}\bigr\}$ & \cref{app:PI:thm4}\\
any linear isomorphism; $K$ cuts, $K\to\infty$ & $m^{3d/4-o(d)}$ & \cref{src:11.6:cor4}\\
\bottomrule
\end{tabularx}
\caption{Lower bounds on the common-cut rank budget. In the fourth row $\rho=\ell^{-4}m^{-24d/\sqrt K-64}$.}
\label{tab:PI:bounds}
\end{table}

Logarithms $\log_m$ are to the base $m$, and $\ln$ is the natural logarithm.
In several statements a number $\Delta$ bounds the exponent of the size of certain sets of labels.
Its value is fixed in each statement, and it differs from the number $\Delta=6d/\sqrt K+3$ of \cref{sec:src:11.6}.
The coefficient field $k$ is arbitrary, except in \cref{sec:app:PI:menu}, where it is a prime field.

\subsection{Near-dense bounds for structured encodings}\label{app:PI:neardense}

This subsection proves the near-dense bounds for the four classes of encodings described at the beginning of this appendix, and listed in the first four rows of \cref{tab:PI:bounds}.
In each case one single product at a supplied cut has an image whose rank is close to the shorter side $A$ of the matrix, so that $BR$ is close to $AB=M$.
For the first three classes the supplied family is the full family of Walsh half-cuts, and the loss in the exponent of $m$ is of order $\sqrt d$.
For the fourth class the supplied family may be any family of $K$ half-cuts.
The loss is then of order $d/\sqrt K$, and the bound is near-dense when $K$ grows.

\subsubsection{Linear reencodings of the label digits}\label{sec:app:PI:linear}

In this subsubsection the alphabet is a power $m=q^L$ of a prime power $q$, with $L\ge1$, and the label of one group is written as a vector of $L$ digits in the finite field $\F_q$.
The field $\F_q$ only serves to write the labels.
The coefficients lie in an arbitrary field $k$, whose characteristic need not be that of $\F_q$.
The labels of all the groups together form a vector of $n=Ld$ digits.
For a set $B$ of groups we write $S_B\subseteq[n]$ for the set of the digits of the groups in $B$.

A cut of the digits into a set $I$ and its complement $J$ sends a tensor to the matrix whose rows are indexed by the values of the digits in $I$ and whose columns are indexed by the values of the digits in $J$.
Let $\pi$ be a partition of the groups.
Up to the order of rows and columns, the matrix of a partition product $\bigotimes_{B\in\pi}f_B$ is the Kronecker product of the matrices of its factors, and the matrix of $f_B$ has $q^{\abs{S_B\cap I}}$ rows and $q^{\abs{S_B\cap J}}$ columns.
So its rank is at most $q^{r_\pi(I)}$, where
\begin{equation}\label{eq:PI:rpi}
r_\pi(I)=\sum_{B\in\pi}\min\bigl\{\abs{S_B\cap I},\ \abs{S_B\cap J}\bigr\} .
\end{equation}
For binary digits this is the accounting of \cref{sec:src:10.4.3}.
\Cref{src:10.4:prop2} shows that for the Walsh partitions no cut of the digits makes $r_\pi(I)$ small for all partitions at once.
One may hope to do better by first mixing all the digits of all the groups by an invertible linear map over $\F_q$, and cutting afterwards.
\Cref{app:PI:thm1} shows that this does not help.
Every such map is at least as costly as a suitable cut of the digits, and the cut is the same for all partitions.

We describe these maps.
Fix the number $n_1$ of digits on the side of the rows, with $0\le n_1\le n$, and put $n_2=n-n_1$.
An invertible linear reencoding of the digits is given by a matrix $G=[G_1\ G_2]\in\GL_n(\F_q)$, where $G_1$ has size $n\times n_1$ and $G_2$ has size $n\times n_2$.
It sends a tensor $F$ to the matrix
\begin{equation}\label{eq:PI:digit-matrix}
H_F(y,z)=F(G_1y+G_2z),\qquad y\in\F_q^{n_1},\ z\in\F_q^{n_2},
\end{equation}
which has $q^{n_1}$ rows and $q^{n_2}$ columns.
Since $G$ is invertible, every label $x$ equals $G_1y+G_2z$ for one pair $(y,z)$, so $H_F$ is the reencoding of $F$ by a bijection, in the sense of the beginning of this appendix.
When $G$ is a permutation matrix, $H_F$ is the matrix of $F$ across a cut of the digits, and we call such reencodings coordinate cuts.
We also fix a list $\Pi$ of partitions of the groups, and we call its members partition types.

The proof takes a cut of the digits from a nonzero term in the expansion of $\det G$.
Then, for a given partition, it builds a product of indicators of linear constraints, one constraint for each pair of digits that the cut separates inside a block.
The constraints are chosen so that, after the reencoding, they still separate the rows from the columns.
The following lemma lets us choose them with coefficients $0$ and $1$, which matters over $\F_2$.

\begin{lemma}\label{app:PI:lem1}
Let $P$ be a polynomial over a field in $r$ pairs of variables $(\alpha_1,\beta_1),\dots,(\alpha_r,\beta_r)$, homogeneous of degree two in each pair separately.
If $P$ vanishes at every point of the grid $\{(1,0),(0,1),(1,1)\}^r$, then $P=0$.
\end{lemma}

\begin{proof}
A binary quadratic form $a\alpha^2+b\alpha\beta+c\beta^2$ takes the values $a$, $c$ and $a+b+c$ at the points $(1,0)$, $(0,1)$ and $(1,1)$.
These three values determine $a$, $b$ and $c$.
So evaluation at the three points is an invertible linear map from the three-dimensional space of binary quadratic forms to the space of triples; its matrix has rows $(1,0,0)$, $(0,0,1)$ and $(1,1,1)$, and determinant $-1$ in every characteristic.
A polynomial that is homogeneous of degree two in each pair is a linear combination of products of $r$ monomials, one for each $h$, the monomial for $h$ being $\alpha_h^2$, $\alpha_h\beta_h$ or $\beta_h^2$.
So the space of these polynomials is the tensor product of $r$ copies of the space of binary quadratic forms.
On this tensor product, evaluation on the grid is the tensor product of the $r$ evaluation maps.
Its matrix is the Kronecker product of $r$ invertible matrices, which is invertible.
Hence a polynomial that vanishes on the grid is zero.
\end{proof}

The theorem says that the cut of the digits found in the determinant of $G$ gives a lower bound for all partition types at once, and that coordinate cuts are optimal among all linear reencodings.

\begin{theorem}\label{app:PI:thm1}
Let $G=[G_1\ G_2]\in\GL_n(\F_q)$ be an invertible linear reencoding of the digits, with $n_1$ digits on the side of the rows.
There is a set $I\subseteq[n]$ of $n_1$ digits, which depends only on $G$, with the following property: for every partition $\pi$ of the groups, some partition product $F$ over $\pi$ of $0/1$ tables has a reencoded matrix $H_F$ of rank at least $q^{r_\pi(I)}$ over every coefficient field.
Consequently, for every list $\Pi$ of partition types and every $n_1$, the smallest value, over all invertible linear reencodings of the digits with $n_1$ digits on the side of the rows, of the largest rank of $H_F$ over the partition products $F$ over members of $\Pi$, is
\begin{equation}\label{eq:PI:minimax}
\min_{\abs I=n_1}\ \max_{\pi\in\Pi}\ q^{r_\pi(I)} ,
\end{equation}
and a coordinate cut attains it.
\end{theorem}

\begin{proof}
The cut comes from the determinant of $G$.
Expand $\det G$ by the generalized Laplace rule along its first $n_1$ columns:
\[
\det G=\sum_{\abs I=n_1}\pm\det G_1[I]\,\det G_2[J] .
\]
Here $I$ runs over the sets of $n_1$ digits, $J=[n]\setminus I$, $G_1[I]$ is the $n_1\times n_1$ submatrix of $G_1$ formed by the rows in $I$, and $G_2[J]$ is the $n_2\times n_2$ submatrix of $G_2$ formed by the rows in $J$.
Since $\det G\neq0$, some term is nonzero.
We fix a set $I$ with $\det G_1[I]\neq0$ and $\det G_2[J]\neq0$.
It depends only on $G$.

Now fix a partition $\pi$ and put $r=r_\pi(I)$.
In each block $B$ of $\pi$ choose $\min\{\abs{S_B\cap I},\abs{S_B\cap J}\}$ disjoint pairs $(i,j)$ with $i\in S_B\cap I$ and $j\in S_B\cap J$.
Altogether we obtain $r$ pairs $(i_1,j_1),\dots,(i_r,j_r)$, and their $2r$ digits are distinct.
For parameters $(\alpha_h,\beta_h)\in\F_q^2$ let $C$ be the $r\times n$ matrix whose row $h$ is $\alpha_he_{i_h}^{\mathsf T}+\beta_he_{j_h}^{\mathsf T}$, where $e_i$ denotes the $i$th unit vector of $\F_q^n$.
Then row $h$ of $CG_1$ is $\alpha_h$ times row $i_h$ of $G_1$ plus $\beta_h$ times row $j_h$ of $G_1$, and the same holds for $CG_2$.

At the point where $(\alpha_h,\beta_h)=(1,0)$ for all $h$, the rows of $CG_1$ are the rows $i_1,\dots,i_r$ of $G_1$.
They are distinct rows of the invertible matrix $G_1[I]$, so they are linearly independent, and some $r\times r$ minor $\mu_1$ of $CG_1$ is nonzero at this point.
As a polynomial in the parameters, $\mu_1$ is therefore nonzero.
Likewise, at the point where $(\alpha_h,\beta_h)=(0,1)$ for all $h$, the rows of $CG_2$ are the rows $j_1,\dots,j_r$ of $G_2$, which are distinct rows of $G_2[J]$, and some $r\times r$ minor $\mu_2$ of $CG_2$ is a nonzero polynomial.
Each row of $CG_1$ and of $CG_2$ is linear in its own pair $(\alpha_h,\beta_h)$ and does not involve the other pairs.
A determinant uses each row once, so $\mu_1$ and $\mu_2$ are homogeneous of degree one in each pair, and $\mu_1\mu_2$ is homogeneous of degree two in each pair.
It is nonzero, because a polynomial ring over a field has no zero divisors.
By \cref{app:PI:lem1} there is a point of $\{(1,0),(0,1),(1,1)\}^r$ at which $\mu_1\mu_2\neq0$, and we fix the parameters at this point.
Then $CG_1$ and $CG_2$ have rank $r$, so the linear maps $y\mapsto CG_1y$ on $\F_q^{n_1}$ and $z\mapsto CG_2z$ on $\F_q^{n_2}$ are both onto $\F_q^r$.

The product is built from the constraints.
For a block $B$ of $\pi$, let $f_B$ be the table on the labels of the groups of $B$ that equals $1$ when $(Cx)_h=0$ for every pair $h$ chosen in $B$, and $0$ otherwise.
The constraint $(Cx)_h=\alpha_hx_{i_h}+\beta_hx_{j_h}$ involves only digits of $S_B$, so $f_B$ is indeed a table on the labels of $B$.
A block in which no pair was chosen gets the constant table $1$.
Every pair was chosen in exactly one block, so the product $F=\bigotimes_{B\in\pi}f_B$ is the indicator of the set $\{x:\ Cx=0\}$, with the values $0$ and $1$ in the coefficient field.
By \eqref{eq:PI:digit-matrix},
\[
H_F(y,z)=\begin{cases}1,& CG_1y+CG_2z=0,\\ 0,&\text{otherwise.}\end{cases}
\]
For each $\xi\in\F_q^r$ choose $y_\xi$ with $CG_1y_\xi=\xi$ and $z_\xi$ with $CG_2z_\xi=-\xi$.
Then $H_F(y_\xi,z_\eta)$ equals $1$ when $\xi=\eta$ and $0$ otherwise.
So the submatrix of $H_F$ on the rows $y_\xi$ and the columns $z_\eta$ is the identity matrix of size $q^r$, and $H_F$ has rank at least $q^r$ over every coefficient field.
The rank is in fact equal to $q^r$, because $H_F(y,z)$ depends only on $CG_1y$ and $CG_2z$, so that $H_F$ has at most $q^r$ distinct rows.
For $r=0$ the product is the constant tensor $1$, whose matrix has rank $1=q^0$.
This proves the first statement.

For the second statement let $\Pi$ be a list of partition types.
By the first statement, every invertible linear reencoding with $n_1$ digits on the side of the rows sends some partition product over a member of $\Pi$ to a matrix of rank at least $\max_{\pi\in\Pi}q^{r_\pi(I)}$, for its own set $I$ of size $n_1$.
So its largest rank is at least the value \eqref{eq:PI:minimax}.
Conversely, let $I$ attain the minimum in \eqref{eq:PI:minimax}, and take the coordinate cut that puts the digits of $I$ on the side of the rows.
As explained before \eqref{eq:PI:rpi}, the matrix of a partition product over $\pi$ is then, up to the order of rows and columns, the Kronecker product of the matrices of its factors, and the matrix of the factor on $B$ has rank at most $q^{\min\{\abs{S_B\cap I},\abs{S_B\cap J}\}}$, the smaller of its two sides.
The rank of a Kronecker product is the product of the ranks of its factors.
So every partition product over $\pi$ has rank at most $q^{r_\pi(I)}$, and the largest rank for this coordinate cut is at most $\max_{\pi\in\Pi}q^{r_\pi(I)}$, which is the value \eqref{eq:PI:minimax}.
\end{proof}

For the Walsh partitions the theorem combines with the Parseval identity of \cref{src:10.4:prop2} to give a near-dense bound for every linear reencoding of the digits.

\begin{corollary}\label{app:PI:cor1}
Let the supplied partitions be the $d-1$ Walsh half-cuts, and let $G$ be an invertible linear reencoding of the digits, with $n_1$ digits on the side of the rows.
Let $B=q^{\max\{n_1,n_2\}}$ be the longer side of the reencoded matrix.
Let $R$ be a number such that every single product $F$ at a Walsh half-cut has $\rank H_F\le R$.
Then
\[
RB\ \ge\ q^{Ld-Ld/(2\sqrt{d-1})}=m^{d-d/(2\sqrt{d-1})}=m^{d-O(\sqrt d)} .
\]
\end{corollary}

\begin{proof}
Let $I$ be the set of digits given by \cref{app:PI:thm1}.
For a group $i\in\F_2^h$ let $S_{\{i\}}$ be the set of its $L$ digits, and put
\[
w_i=\abs{I\cap S_{\{i\}}}-L/2,\qquad W=\sum_iw_i,\qquad \widehat w(v)=\sum_i\chi_v(i)w_i .
\]
Then $\abs{w_i}\le L/2$.
The characters satisfy $\sum_{v\in\F_2^h}\chi_v(i)\chi_v(i')=d$ for $i=i'$ and $=0$ otherwise, so $\sum_{v}\widehat w(v)^2=d\sum_iw_i^2$.
The term with $v=0$ is $W^2$, and therefore
\[
\sum_{v\neq0}\widehat w(v)^2=d\sum_iw_i^2-W^2\le d\cdot d\,\frac{L^2}{4}=\frac{L^2d^2}{4} .
\]
The sum has $d-1$ terms, so some $v\neq0$ has $\abs{\widehat w(v)}\le Ld/(2\sqrt{d-1})$.
We fix it.

We compute $r_{\pi_v}(I)$ for the partition $\pi_v=\{S_v,T_v\}$.
For a block $Z\in\pi_v$ put $c_Z=\sum_{i\in Z}w_i$.
The block has $d/2$ groups, so $\abs{S_Z\cap I}=Ld/4+c_Z$ and $\abs{S_Z\cap J}=Ld/2-\abs{S_Z\cap I}=Ld/4-c_Z$, and the smaller of the two is $Ld/4-\abs{c_Z}$.
Since $c_{S_v}=(W+\widehat w(v))/2$ and $c_{T_v}=(W-\widehat w(v))/2$, the identity $\abs{a+b}+\abs{a-b}=2\max\{\abs a,\abs b\}$ gives
\[
r_{\pi_v}(I)=\frac{Ld}{2}-\max\bigl\{\abs W,\abs{\widehat w(v)}\bigr\} .
\]
Moreover $n_1=\abs I=Ld/2+W$ and $n_2=Ld/2-W$, so $\min\{n_1,n_2\}=Ld/2-\abs W$ and $\max\{n_1,n_2\}=Ld/2+\abs W$.
Hence
\[
r_{\pi_v}(I)\ \ge\ \frac{Ld}{2}-\abs W-\abs{\widehat w(v)}\ =\ \min\{n_1,n_2\}-\abs{\widehat w(v)} .
\]
By \cref{app:PI:thm1} some single product at $S_v\mid T_v$ has a reencoded matrix of rank at least $q^{r_{\pi_v}(I)}$, so $R\ge q^{\min\{n_1,n_2\}-\abs{\widehat w(v)}}$.
Multiplying by $B=q^{\max\{n_1,n_2\}}$ gives
\[
RB\ \ge\ q^{n-\abs{\widehat w(v)}}\ \ge\ q^{Ld-Ld/(2\sqrt{d-1})} ,
\]
and $q^L=m$.
The last equality of the statement holds because $d/(2\sqrt{d-1})\le\sqrt d$ for $d\ge2$, an inequality that is equivalent to $d^2\le4d(d-1)$.
\end{proof}

\begin{remark}\label{app:PI:rem1}
The set $I$ of \cref{app:PI:thm1} serves all partition types at once.
So the conclusion persists if the budget gives each partition type its own weight, for instance the number of terms of that type in the input.
The theorem exhibits witness matrices that have the asserted rank, so a sharper estimate of the ranks of the factors cannot remove the obstruction.
In \cref{app:PI:cor1} neither the number $L$ of digits of a group, nor an unbalanced split $n_1\neq n_2$, nor a linear mixing of the digits helps.
The folded condenser with two sides of \cref{loc:S15a:fold-general}, applied to the reencoded matrix with the row digits and the column digits as its two chunks, has $(A+B-1)R\ge BR$ probes.
So for the Walsh partitions no linear mixing of the digits brings this family below $m^{d-d/(2\sqrt{d-1})}$ probes, and no fixed fraction of the exponent $d$ is saved.
The result does not cover a transform chosen after seeing the tables, algorithms that combine many cuts or many witnesses chosen in other ways, or mixed-cut zero testing itself.
Bijections of the labels that are not linear are treated in \cref{sec:app:PI:bijections}.
\end{remark}

\subsubsection{Chain weights, Walsh splits and induced matchings}\label{sec:app:PI:tools}

The bounds for the second, third and fourth classes of encodings rest on three tools.
The first measures how much information a label carries in each group, when the label is drawn uniformly from a finite set and its coordinates are read in the fixed order of the groups.
The second uses this measure to find a Walsh half-cut across which most labels of every row and of every column of a matrix split their information evenly.
The third extracts a large induced matching from a bipartite graph, using only edges whose endpoints have small degree.
The first two tools are the arguments of the proof of \cref{src:11.6:lem3}, where they are applied to one set of labels.
Here we apply them to all the rows and all the columns of a matrix at once, with an arbitrary set of groups in place of a side of a cut and an arbitrary threshold, so we state them in this form and repeat the short proofs.

\begin{lemma}\label{app:PI:lem2}
Let $X\subseteq[m]^d$ be a nonempty set of labels, let $Y$ be a uniformly random element of $X$, and fix the order of the groups.
For $x\in X$ and a group $i$, let $p_i(x)$ be the probability that $Y_i=x_i$, given that $Y$ agrees with $x$ at all groups before $i$, and put $a_i(x)=-\log_mp_i(x)$.
\begin{enumerate}[label=(\roman*)]
\item For every $x\in X$, $\sum_ia_i(x)=\log_m\abs X$.
\item For every group $i$, the average of $a_i(x)^2$ over $x\in X$ is less than $9$.
\item For every set $S$ of groups and every $u\ge0$, at most $m^{-u}\abs X$ labels $x\in X$ satisfy
\[
\Pr[Y_S=x_S]>m^{u-\sum_{i\in S}a_i(x)} .
\]
\end{enumerate}
\end{lemma}

\begin{proof}
(i) The conditional probabilities $p_i(x)$, taken along the order of the groups, multiply to the probability of $x$, which is $1/\abs X$.
Taking $-\log_m$ gives the identity.

(ii) Fix a group $i$ and a prefix, that is, values at the groups before $i$ that occur in $X$.
Given the prefix, $Y_i$ takes at most $m$ values.
For $t\ge1$, the values whose conditional probability is less than $m^{-t}$ have total conditional probability less than $m\cdot m^{-t}=m^{1-t}$.
Since $a_i(Y)>t$ means that the conditional probability of $Y_i$ is less than $m^{-t}$, we get $\Pr[a_i(Y)>t]\le m^{1-t}$ for $t\ge1$, given every prefix and hence also on average.
For $t<1$ we use the bound $1$.
Therefore
\[
\mathbb E\,a_i(Y)^2=\int_0^\infty2t\Pr[a_i(Y)>t]\,dt\le\int_0^12t\,dt+\int_1^\infty2t\,m^{1-t}\,dt=1+\frac2{\ln m}+\frac2{(\ln m)^2} .
\]
Since $\ln m\ge\ln2>0.69$, the right side is less than $1+2.9+4.3<9$.

(iii) We define a second distribution $Q$ on $[m]^d$ coordinate by coordinate, along the order of the groups.
At a group $i\notin S$ it uses the conditional distribution of $Y_i$ given all the preceding coordinates.
At a group $i\in S$ it uses the conditional distribution of $Y_i$ given only the preceding coordinates in $S$.
At a prefix that has probability zero any distribution on $[m]$ may be used.
Then $Q$ is a probability distribution on $[m]^d$.
For $x\in X$ every conditioning event above has positive probability.
The factors of $Q(x)$ and of $\Pr[Y=x]$ at the groups outside $S$ agree.
The factors of $Q(x)$ at the groups in $S$ multiply to $\Pr[Y_S=x_S]$, by the chain rule for the distribution of $Y_S$.
Hence, for $x\in X$,
\[
\frac{Q(x)}{\Pr[Y=x]}=\frac{\Pr[Y_S=x_S]}{\prod_{i\in S}p_i(x)}=\Pr[Y_S=x_S]\,m^{\sum_{i\in S}a_i(x)} .
\]
The mean of this ratio over $Y$ is $\sum_{x\in X}Q(x)\le1$.
By Markov's inequality the ratio exceeds $m^u$ with probability at most $m^{-u}$, which is (iii).
\end{proof}

For a particular label, $\Pr[Y_S=x_S]$ may well exceed $\prod_{i\in S}p_i(x)$, because dropping the conditions on the groups outside $S$ can increase a probability.
Part (iii) says that the labels for which it exceeds this product by more than the factor $m^u$ are few.
It is proved by a likelihood ratio and not by an inequality between entropies.

Now let $\tau$ be a bijection from $[m]^d$ onto the cells of $[A]\times[B]$.
For a label $x$ we write $X^{\mathrm{row}}(x)$ for the set of the $B$ labels whose cells lie in the row of $\tau(x)$, and $X^{\mathrm{col}}(x)$ for the set of the $A$ labels whose cells lie in the column of $\tau(x)$.
Let $\mathcal K$ be a supplied family of $K$ half-cuts, and let $\theta>0$ satisfy
\begin{equation}\label{eq:PI:theta}
\theta^2\ \ge\ 72\,d^2/K .
\end{equation}
This holds for $\theta=12d/\sqrt K$.
When $\mathcal K$ is the full family, $K=d-1$ and it also holds for $\theta=12\sqrt d$, because $144d\ge72d^2/(d-1)$ is equivalent to $2(d-1)\ge d$.
We say that a half-cut $S\mid T$ splits a label $x$ evenly if, for $Z=S$ and for $Z=T$,
\begin{equation}\label{eq:PI:even}
\abs{\{y\in X^{\mathrm{row}}(x):\ y_Z=x_Z\}}\le\sqrt B\,m^{\theta+6},\qquad
\abs{\{y\in X^{\mathrm{col}}(x):\ y_Z=x_Z\}}\le\sqrt A\,m^{\theta+6} .
\end{equation}
The lemma says that a random half-cut of the family splits a random label evenly with large probability.

\begin{lemma}\label{app:PI:lem3}
Let $\tau$, $\mathcal K$ and $\theta$ be as above.
Choose a label $x$ uniformly in $[m]^d$ and a half-cut uniformly in $\mathcal K$, independently.
The half-cut fails to split $x$ evenly with probability at most $1/16+4m^{-6}\le1/8$.
In particular some half-cut of $\mathcal K$ splits at least $7M/8$ labels evenly.
\end{lemma}

\begin{proof}
For a label $x$ let $a_i(x)$ be the weights of \cref{app:PI:lem2} for the set $X^{\mathrm{row}}(x)$, and $b_i(x)$ the weights for the set $X^{\mathrm{col}}(x)$.
Every label lies in one row and one column, so these are functions of $x$.
By \cref{app:PI:lem2}(i), $\sum_ia_i(x)=\log_mB$ and $\sum_ib_i(x)=\log_mA$.
A uniform label of $[m]^d$ is a uniform row followed by a uniform label of that row, because every row holds $B$ labels.
So \cref{app:PI:lem2}(ii) gives $\mathbb E_x\sum_ia_i(x)^2<9d$, and in the same way $\mathbb E_x\sum_ib_i(x)^2<9d$.

For real numbers $c_i$, $i\in\F_2^h$, the orthogonality of the characters gives
\[
\sum_{v\in\F_2^h}\Bigl(\sum_i\chi_v(i)c_i\Bigr)^2=d\sum_ic_i^2 ,
\]
and $\sum_i\chi_v(i)c_i=\sum_{i\in S_v}c_i-\sum_{i\in T_v}c_i$.
The sum over the $K$ half-cuts of $\mathcal K$ is at most the sum over all $v$, so the average over the half-cuts of $\mathcal K$ of the squared difference of the two side sums is at most $(d/K)\sum_ic_i^2$.
With $c_i=a_i(x)$, and averaging over $x$,
\[
\mathbb E_{x,\,S\mid T}\Bigl(\sum_{i\in S}a_i(x)-\sum_{i\in T}a_i(x)\Bigr)^2<\frac{9d^2}K .
\]
By Markov's inequality and \eqref{eq:PI:theta}, the absolute difference exceeds $2\theta$ with probability less than $9d^2/(4K\theta^2)\le1/32$.
The same holds for the weights $b_i$.
When the difference is at most $2\theta$, each of the two side sums is at least $(\log_mB)/2-\theta$, because they add up to $\log_mB$.
Likewise each side sum of the $b_i$ is then at least $(\log_mA)/2-\theta$.

Now fix the half-cut $S\mid T$.
Apply \cref{app:PI:lem2}(iii) with $u=6$ in every row, once with $S$ and once with $T$, and in every column, again with $S$ and with $T$.
In every row the exceptional labels form a fraction at most $m^{-6}$ of the row, and the same holds in every column.
So for a uniform label these four exceptional events have total probability at most $4m^{-6}$.

Suppose that none of the six events has occurred, and let $Z\in\{S,T\}$.
For $y$ uniform in $X^{\mathrm{row}}(x)$,
\[
\Pr[y_Z=x_Z]\le m^{6-\sum_{i\in Z}a_i(x)}\le m^{6-(\log_mB)/2+\theta}=\frac{m^{\theta+6}}{\sqrt B} .
\]
The number of labels of the row that agree with $x$ on $Z$ is $B$ times this probability, which is at most $\sqrt B\,m^{\theta+6}$.
In the same way the number of labels of the column that agree with $x$ on $Z$ is at most $\sqrt A\,m^{\theta+6}$.
So the half-cut splits $x$ evenly, and the failure probability is at most $1/32+1/32+4m^{-6}$.
Since $m\ge2$, $4m^{-6}\le1/16$.
The last assertion follows by averaging over the half-cuts.
\end{proof}

The third tool is a greedy choice of an induced matching.

\begin{lemma}\label{app:PI:lem4}
Let $\Gamma$ be a bipartite graph whose two sides are the rows and the columns of a matrix, and let $\mathcal C$ be a set of edges of $\Gamma$ such that both endpoints of every edge of $\mathcal C$ have degree at most $\lambda\ge1$ in $\Gamma$.
Then $\mathcal C$ contains an induced matching of $\Gamma$ with at least $\abs{\mathcal C}/(2\lambda^2)$ edges, that is, a set of edges with distinct rows and distinct columns such that $\Gamma$ has no edge from the row of one of them to the column of another.
If a matrix has all its nonzero entries at edges of $\Gamma$ and a nonzero entry at every edge of an induced matching of $\Gamma$ with $t$ edges, then its rank is at least $t$.
\end{lemma}

\begin{proof}
Repeat the following step while $\mathcal C$ is not empty.
Take an edge $(u,w)\in\mathcal C$, add it to the matching, and delete from $\mathcal C$ every edge whose row is adjacent to $w$ in $\Gamma$ and every edge whose column is adjacent to $u$ in $\Gamma$.
The edge $(u,w)$ itself is deleted, since $u$ is adjacent to $w$.
The column $w$ has at most $\lambda$ neighbours, because $(u,w)\in\mathcal C$.
A neighbour of $w$ that is the row of an edge of $\mathcal C$ has degree at most $\lambda$, so it is the row of at most $\lambda$ edges of $\mathcal C$.
So at most $\lambda^2$ edges are deleted because their row is adjacent to $w$, and in the same way at most $\lambda^2$ because their column is adjacent to $u$.
Each step deletes at most $2\lambda^2$ edges, so there are at least $\abs{\mathcal C}/(2\lambda^2)$ steps.

Let $(u_1,w_1)$ be chosen before $(u_2,w_2)$.
When $(u_1,w_1)$ was chosen, $(u_2,w_2)$ was not deleted, so $u_2$ is not adjacent to $w_1$ and $w_2$ is not adjacent to $u_1$.
In particular $u_2\neq u_1$ and $w_2\neq w_1$, since $u_1$ is adjacent to $w_1$.
So the chosen edges form an induced matching.

For the last assertion, order the matched rows and the matched columns so that the edges of the matching are on the diagonal.
The submatrix on these rows and columns has nonzero diagonal entries, and its other entries are at positions that are not edges of $\Gamma$, so they are zero.
It is a diagonal matrix of size $t$ with nonzero diagonal, and its rank is $t$.
\end{proof}

\subsubsection{Arbitrary bijections of the labels}\label{sec:app:PI:bijections}

We now drop linearity.
The labels are sent to the cells of an $A\times B$ rectangle by an arbitrary bijection $\tau$, with $AB=M$ and $A\le B$.
Nothing is assumed about $\tau$.
It need not respect digits or scopes, and it need not be cheap to evaluate.
Each row of the matrix holds $B$ labels and each column holds $A$ labels, chosen in an arbitrary way.

The idea of the proof is the following.
By \cref{app:PI:lem3}, for a suitable Walsh half-cut $S\mid T$, most labels $x$ share their half-label $x_S$ with only about $\sqrt B$ other labels of their row, and the same holds for $x_T$, and for the column with $\sqrt A$ in place of $\sqrt B$.
We keep every half-label on $S$ and every half-label on $T$ independently with probability about $1/\sqrt B$, and we take the indicator of the kept labels as our product.
Given that a label $x$ is kept, a label of its row that shares one half-label with $x$ is kept with probability about $1/\sqrt B$, and a label that shares none with probability about $1/B$.
So the expected number of kept labels in the row of $x$ is bounded by a constant times $m^{\theta+6}$, and the same holds for its column.
The greedy choice of \cref{app:PI:lem4} then finds an induced matching of size about $Am^{-2\theta-12}$ among the kept labels.
The lemma states the matching together with the sizes of the kept sets, which are needed again in \cref{sec:app:PI:menu}.

\begin{lemma}\label{app:PI:lem5}
Let $\tau$ be a bijection from $[m]^d$ onto the cells of $[A]\times[B]$, with $A\le B$ and $AB=M$, let the supplied family be the full family of Walsh half-cuts, and put $\Delta=12\sqrt d+6$.
There are a Walsh half-cut $S\mid T$, sets $Y_1\subseteq[m]^S$ and $Y_2\subseteq[m]^T$ with $\abs{Y_1},\abs{Y_2}\le33\sqrt A$, and a set $\mathcal X\subseteq Y_1\times Y_2$ of
\[
t\ \ge\ \frac{A}{67600\,m^{2\Delta}}
\]
labels, with the following properties.
\begin{enumerate}[label=(\roman*)]
\item The cells $\tau(x)$, $x\in\mathcal X$, lie in distinct rows and in distinct columns.
\item For distinct $x,x'\in\mathcal X$, the cell in the row of $\tau(x)$ and the column of $\tau(x')$ holds a label outside $Y_1\times Y_2$.
\end{enumerate}
Consequently, for every table $g$ on $[m]^S$ that vanishes outside $Y_1$, the submatrix of $(g\otimes\one_{Y_2})_\tau$ on the rows and the columns of the cells $\tau(x)$, $x\in\mathcal X$, is diagonal, with the entry $g(x_S)$ at the cell $\tau(x)$.
\end{lemma}

\begin{proof}
The cut comes from \cref{app:PI:lem3}, applied with $\theta=12\sqrt d$, so that $\theta+6=\Delta$.
Some Walsh half-cut $S\mid T$ splits at least $7M/8$ labels evenly.
We fix it, and we call these labels good.
By \eqref{eq:PI:even}, for a good label $x$ at most $\sqrt B\,m^\Delta$ labels of its row agree with it on $S$, at most $\sqrt B\,m^\Delta$ agree with it on $T$, and the same bounds hold in its column with $\sqrt A$ in place of $\sqrt B$.

The product is chosen at random.
Put $\sigma=1/\ceil{\sqrt B}$.
Choose $Y_1\subseteq[m]^S$ and $Y_2\subseteq[m]^T$ at random, keeping each half-label independently with probability $\sigma$.
Since $\ceil{\sqrt B}\le2\sqrt B$, we have $1/(4B)\le\sigma^2\le1/B$.
We say that a label $y$ is kept when $y\in Y_1\times Y_2$, which happens with probability $\sigma^2$.
Let $\Gamma$ be the bipartite graph on the rows and the columns of the rectangle whose edges are the cells $\tau(y)$ of the kept labels $y$.
It is the support of $(\one_{Y_1}\otimes\one_{Y_2})_\tau$.

Fix a good label $x$, and condition on the event that $x$ is kept.
A label $y\neq x$ cannot agree with $x$ on both $S$ and $T$.
If it agrees with $x$ on one side, it is kept with conditional probability $\sigma$, and otherwise with conditional probability $\sigma^2$.
The degree of the row of $\tau(x)$ in $\Gamma$ is the number of kept labels in this row.
Counting $x$ itself, the at most $2\sqrt B\,m^\Delta$ labels of the row that agree with $x$ on one side, and the at most $B$ labels of the row, the conditional expectation of this degree is at most
\[
1+2\sqrt B\,m^\Delta\sigma+B\sigma^2\le1+2m^\Delta+1\le4m^\Delta ,
\]
because $\sigma\le1/\sqrt B$ and $m^\Delta\ge1$.
In the same way the degree of the column of $\tau(x)$ has conditional expectation at most $1+2\sqrt A\,m^\Delta\sigma+A\sigma^2\le4m^\Delta$, because $A\le B$.
The sets $[m]^S$ and $[m]^T$ have $m^{d/2}=\sqrt{AB}$ elements each.
So, given that $x$ is kept, $\abs{Y_1}$ has conditional expectation at most $1+\sqrt{AB}\,\sigma\le1+\sqrt A\le2\sqrt A$, and so has $\abs{Y_2}$.

Put $\lambda=\ceil{64m^\Delta}$ and $\lambda_0=\ceil{32\sqrt A}$.
By Markov's inequality, each of the four events that the row degree exceeds $\lambda$, that the column degree exceeds $\lambda$, that $\abs{Y_1}>\lambda_0$, and that $\abs{Y_2}>\lambda_0$ has conditional probability at most $1/16$.
So with conditional probability at least $3/4$ none of them occurs.
In that case we call $x$ a candidate.
The expected number of candidates is at least
\[
\frac{7M}8\cdot\sigma^2\cdot\frac34\ \ge\ \frac{7AB}8\cdot\frac1{4B}\cdot\frac34=\frac{21A}{128}>\frac A8 .
\]
We fix a choice of $Y_1$ and $Y_2$ with at least $A/8$ candidates.
There is at least one candidate, so $\abs{Y_1},\abs{Y_2}\le\lambda_0\le33\sqrt A$ for this choice.

The matching comes from \cref{app:PI:lem4}.
The cells of the candidates are edges of $\Gamma$ whose two endpoints have degree at most $\lambda$.
By that lemma they contain an induced matching of $\Gamma$ with
\[
t\ \ge\ \frac{A/8}{2\lambda^2}=\frac{A}{16\lambda^2}\ \ge\ \frac{A}{16\cdot65^2\,m^{2\Delta}}=\frac{A}{67600\,m^{2\Delta}}
\]
edges, where we used $\lambda\le64m^\Delta+1\le65m^\Delta$.
Let $\mathcal X$ be the set of the candidates whose cells form the matching.
Then $\mathcal X\subseteq Y_1\times Y_2$ and (i) holds.
For distinct $x,x'\in\mathcal X$, the cell in the row of $\tau(x)$ and the column of $\tau(x')$ is not an edge of $\Gamma$, so its label is not kept, which is (ii).

For the consequence, the coefficient of $g\otimes\one_{Y_2}$ at a label $y$ is $g(y_S)\one_{Y_2}(y_T)$, and it vanishes unless $y\in Y_1\times Y_2$.
At the cell $\tau(x)$ with $x\in\mathcal X$ it is $g(x_S)$.
The other cells of the submatrix hold labels outside $Y_1\times Y_2$ by (ii), so their entries are zero.
\end{proof}

The theorem takes for both factors the indicators of the kept sets.

\begin{theorem}\label{app:PI:thm2}
Let $\tau$ be any bijection from $[m]^d$ onto the cells of $[A]\times[B]$, with $A\le B$ and $AB=M$, and let the supplied family be the full family of Walsh half-cuts.
Put $\Delta=12\sqrt d+6$ and $E=2\Delta+30$.
There are a Walsh half-cut and a product $F$ of two $0/1$ tables at it such that $F_\tau$ has rank at least $Am^{-E}$ over every coefficient field.
Hence every common-cut rank budget of the reencoding by $\tau$ satisfies
\[
RB\ \ge\ m^{d-E}=m^{d-O(\sqrt d)} .
\]
\end{theorem}

\begin{proof}
Take $S\mid T$, $Y_1$, $Y_2$ and $\mathcal X$ from \cref{app:PI:lem5}, and $F=\one_{Y_1}\otimes\one_{Y_2}$, which is a product of two $0/1$ tables at $S\mid T$.
By the last assertion of the lemma with $g=\one_{Y_1}$, the matrix $F_\tau$ has an identity submatrix of size $t$, so its rank is at least $t$ over every coefficient field.
Since $67600<2^{30}\le m^{30}$, we get $t\ge Am^{-2\Delta-30}=Am^{-E}$.
So $R\ge Am^{-E}$, and $RB\ge ABm^{-E}=m^{d-E}$.
Here $E=24\sqrt d+42=O(\sqrt d)$.
\end{proof}

\begin{remark}\label{app:PI:rem2}
The theorem bounds the rank of a permitted term from below, and it does not depend on any chosen representation of that term.
It covers arbitrary permutations of the labels, including any mixing of the digits in any base, and every shape of the rectangle.
So no such encoding gives a fixed saving of the exponent $d$ through this rank budget.
The proof does not need the whole support graph of the random product to have small degrees.
It only uses the candidates, whose degrees are small, and an induced matching in the full support graph.
For the linear reencodings of the digits, \cref{app:PI:cor1} gives the smaller loss $d/(2\sqrt{d-1})$ in the exponent.
\end{remark}

\subsubsection{Sparse invertible linear maps}\label{sec:app:PI:sparse}

A bijection of the labels moves every coefficient to a new cell, but it never adds two coefficients.
We now allow linear combinations.
Let $L\colon V\to k^{A\times B}$ be an invertible linear map, with $A\le B$ and $AB=M$.
We write its matrix with the rows indexed by the cells $c$ of the rectangle and the columns indexed by the labels $x$, so that its entries are $L_{c,x}$ and the entry of $L(F)$ at the cell $c$ is $\sum_xL_{c,x}F(x)$.
Let $\ell\ge1$ be such that this $M\times M$ matrix has at most $\ell M$ nonzero entries, and call $\ell$ the average sparsity of $L$.
Nothing is assumed about the values of the entries, about the shape of their support, or about the number of nonzero entries in a single row or column.

The proof follows that of \cref{app:PI:thm2}, with three changes.
Firstly, the determinant of $L$ provides a bijection $\tau$ with $L_{\tau(x),x}\neq0$ for every label $x$, and $\tau$ takes the place of the bijection of \cref{app:PI:thm2}.
We call $\tau(x)$ the designated cell of $x$.
Secondly, a row of the matrix now receives contributions from many labels, and one label may contribute to several cells of the row.
We compare the distribution of the labels of these contributions with the uniform distribution on the labels designated to the row.
On most labels the comparison loses only a factor $m^6$, and no factor depending on $\ell$.
Thirdly, the entry of the image at a designated cell equals the coefficient of its label only when no other kept label contributes to the cell.
We lower the probability of keeping a half-label by a factor of order $\ell$, so that this happens with large probability.

We use the following notation.
For a row $u$ of the rectangle, the incidence list $\mathcal I_u$ is the list of the pairs $(x,w)$ with $L_{(u,w),x}\neq0$, where $x$ is a label and $(u,w)$ is a cell of the row $u$.
For a column $w$, the incidence list $\mathcal I^w$ is the list of the pairs $(x,u)$ with $L_{(u,w),x}\neq0$.
A label may occur several times in a list.
Let $Q_u$ be the distribution of the label of a uniformly random element of $\mathcal I_u$, and let $Q^w$ be the same for $\mathcal I^w$.
These lists are not empty, by \cref{app:PI:lem6}(i) below.
The fan-out $\deg_{\mathrm{out}}(x)$ of a label $x$ is the number of nonzero entries in the column $x$ of the matrix of $L$, and the fan-in $\deg_{\mathrm{in}}(c)$ of a cell $c$ is the number of nonzero entries in the row $c$.
Each of the sums $\sum_u\abs{\mathcal I_u}$, $\sum_w\abs{\mathcal I^w}$, $\sum_x\deg_{\mathrm{out}}(x)$ and $\sum_c\deg_{\mathrm{in}}(c)$ is the total number of nonzero entries, which is at most $\ell M$.

\begin{lemma}\label{app:PI:lem6}
\begin{enumerate}[label=(\roman*)]
\item There is a bijection $\tau$ from $[m]^d$ onto the cells of $[A]\times[B]$ with $L_{\tau(x),x}\neq0$ for every label $x$.
\item Fix such a bijection.
For a row $u$ let $P_u$ be the uniform distribution on the $B$ labels designated to $u$, that is, the labels $x$ for which $\tau(x)$ lies in the row $u$.
For every set $Z$ of groups, at most $m^{-6}B$ of these labels $x$ satisfy
\[
Q_u(X_Z=x_Z)>m^6\,P_u(X_Z=x_Z) .
\]
Here $X$ denotes a random label with the distribution named in front of it.
The same holds for every column $w$, with $P^w$, $Q^w$ and $A$ in place of $P_u$, $Q_u$ and $B$, where $P^w$ is the uniform distribution on the $A$ labels designated to $w$.
\end{enumerate}
\end{lemma}

\begin{proof}
(i) The matrix of $L$ is a nonsingular square matrix whose rows are indexed by the cells and whose columns are indexed by the labels.
In the Leibniz expansion of its determinant, the terms are indexed by the bijections $\tau$ from the labels to the cells, and the term of $\tau$ is $\pm\prod_xL_{\tau(x),x}$.
The determinant is nonzero, so some term is nonzero.
In particular the list $\mathcal I_u$ contains the pairs of the labels designated to $u$, and $\mathcal I^w$ those designated to $w$, so the lists are not empty.

(ii) Let $\mathcal Y$ be the set of the values $y\in[m]^Z$ with $P_u(X_Z=y)>0$.
The average of the ratio $Q_u(X_Z=x_Z)/P_u(X_Z=x_Z)$ over $x$ drawn from $P_u$ is
\[
\sum_{y\in\mathcal Y}P_u(X_Z=y)\,\frac{Q_u(X_Z=y)}{P_u(X_Z=y)}=\sum_{y\in\mathcal Y}Q_u(X_Z=y)\le1 .
\]
By Markov's inequality the ratio exceeds $m^6$ with probability at most $m^{-6}$.
The argument for a column is the same.
\end{proof}

The bound in (ii) uses no relation between the incidence list and the designated labels, and this is why no factor $\ell$ appears in it.
We now choose a half-cut.
As in \cref{sec:app:PI:tools}, the family of half-cuts and the number $\theta$ are general, because \cref{app:PI:thm4} needs an arbitrary family.

\begin{lemma}\label{app:PI:lem7}
Let $L$, $\ell$ and $\tau$ be as above, let $\mathcal K$ be a supplied family of $K$ half-cuts, let $\theta$ satisfy \eqref{eq:PI:theta}, and put $\Delta=\theta+12$.
For a half-cut $S\mid T$ of $\mathcal K$ call a label $x$ good if the following three conditions hold, where $u$ is the row and $w$ is the column of $\tau(x)$.
\begin{enumerate}[label=(\alph*)]
\item The half-cut $S\mid T$ splits $x$ evenly for $\tau$, in the sense of \eqref{eq:PI:even}.
\item For $Z=S$ and for $Z=T$, $Q_u(X_Z=x_Z)\le m^6P_u(X_Z=x_Z)$ and $Q^w(X_Z=x_Z)\le m^6P^w(X_Z=x_Z)$.
\item $\abs{\mathcal I_u}\le16\ell B$, $\abs{\mathcal I^w}\le16\ell A$, $\deg_{\mathrm{out}}(x)\le16\ell$ and $\deg_{\mathrm{in}}(\tau(x))\le16\ell$.
\end{enumerate}
Then some half-cut $S\mid T$ of $\mathcal K$ has at least $M/2$ good labels.
For a good label $x$ and for $Z=S$ and $Z=T$, at most $16\ell\sqrt B\,m^\Delta$ elements of $\mathcal I_u$ have a label that agrees with $x$ on $Z$, and at most $16\ell\sqrt A\,m^\Delta$ elements of $\mathcal I^w$ have such a label.
\end{lemma}

\begin{proof}
Choose a label $x$ uniformly in $[m]^d$ and a half-cut uniformly in $\mathcal K$, independently.
By \cref{app:PI:lem3}, condition (a) fails with probability at most $1/8$.
A uniform label is a uniform row followed by a uniform label designated to that row, because $\tau$ is a bijection and every row has $B$ designated labels.
The same holds for columns.
So, by \cref{app:PI:lem6}(ii), for every fixed half-cut each of the four inequalities of (b) fails with probability at most $m^{-6}$, and together they fail with probability at most $4m^{-6}\le1/16$.
For (c), the average of $\abs{\mathcal I_u}/B$ over $x$, with $u$ the row of $\tau(x)$, is
\[
\frac1M\sum_uB\cdot\frac{\abs{\mathcal I_u}}B=\frac1M\sum_u\abs{\mathcal I_u}\le\ell ,
\]
because $B$ labels are designated to every row.
In the same way the averages of $\abs{\mathcal I^w}/A$, of $\deg_{\mathrm{out}}(x)$, and of $\deg_{\mathrm{in}}(\tau(x))$ are at most $\ell$; for the last one we use that $\tau$ is a bijection, so that the average is $\frac1M\sum_c\deg_{\mathrm{in}}(c)$.
By Markov's inequality each of the four inequalities of (c) fails with probability at most $1/16$, and together they fail with probability at most $1/4$.
Altogether $x$ fails to be good with probability at most $1/8+1/16+1/4=7/16<1/2$.
Averaging over the half-cuts, some half-cut of $\mathcal K$ has at least $M/2$ good labels.

Let $x$ be good and $Z\in\{S,T\}$.
By (a), at most $\sqrt B\,m^{\theta+6}$ of the $B$ labels designated to $u$ agree with $x$ on $Z$, so $P_u(X_Z=x_Z)\le m^{\theta+6}/\sqrt B$.
The number of elements of $\mathcal I_u$ whose label agrees with $x$ on $Z$ is $\abs{\mathcal I_u}\,Q_u(X_Z=x_Z)$.
By (b) and (c) this is at most
\[
16\ell B\cdot m^6\cdot\frac{m^{\theta+6}}{\sqrt B}=16\ell\sqrt B\,m^{\theta+12}=16\ell\sqrt B\,m^\Delta .
\]
The bound for the column is obtained in the same way.
\end{proof}

The next lemma is the analogue of \cref{app:PI:lem5}.
The graph in which we look for an induced matching is now the potential support of the image: a cell is an edge when some kept label has a nonzero coefficient there.
This graph contains the support of the image of every input that vanishes outside the kept labels, over every field, because cancellations can only remove edges.

\begin{lemma}\label{app:PI:lem8}
Let $L$, $\ell$, $\tau$, $\mathcal K$, $\theta$ and $\Delta=\theta+12$ be as in \cref{app:PI:lem7}, and put $E_0=2\Delta+40$.
There are a half-cut $S\mid T$ of $\mathcal K$, sets $Y_1\subseteq[m]^S$ and $Y_2\subseteq[m]^T$ with $\abs{Y_1},\abs{Y_2}\le33\sqrt A$, and a set $\mathcal X\subseteq Y_1\times Y_2$ of
\[
t\ \ge\ A\,\ell^{-4}m^{-E_0}
\]
labels, with the following properties.
\begin{enumerate}[label=(\roman*)]
\item The cells $\tau(x)$, $x\in\mathcal X$, lie in distinct rows and in distinct columns.
\item For $x\in\mathcal X$, the only label $y\in Y_1\times Y_2$ with $L_{\tau(x),y}\neq0$ is $y=x$.
\item For distinct $x,x'\in\mathcal X$, let $c$ be the cell in the row of $\tau(x)$ and the column of $\tau(x')$.
Then $L_{c,y}=0$ for every $y\in Y_1\times Y_2$.
\end{enumerate}
Consequently, for every $H\in V$ that vanishes outside $Y_1\times Y_2$, the submatrix of $L(H)$ on the rows and the columns of the cells $\tau(x)$, $x\in\mathcal X$, is diagonal, with the entry $L_{\tau(x),x}H(x)$ at the cell $\tau(x)$.
\end{lemma}

\begin{proof}
By \cref{app:PI:lem7} we fix a half-cut $S\mid T$ of $\mathcal K$ with at least $M/2$ good labels.

Put $\sigma=1/\ceil{256\ell\sqrt B}$, and choose $Y_1\subseteq[m]^S$ and $Y_2\subseteq[m]^T$ at random, keeping each half-label independently with probability $\sigma$.
Since $\ell\sqrt B\ge1$, we have $\ceil{256\ell\sqrt B}\le257\ell\sqrt B$, and so
\[
\frac1{257\ell\sqrt B}\le\sigma\le\frac1{256\ell\sqrt B} .
\]
A label $y$ is kept when $y\in Y_1\times Y_2$.
Let $\Gamma$ be the bipartite graph on the rows and the columns of the rectangle whose edges are the cells $c$ such that $L_{c,y}\neq0$ for some kept label $y$.
For every $H$ that vanishes outside $Y_1\times Y_2$, all nonzero entries of $L(H)$ are at edges of $\Gamma$.

Fix a good label $x$, let $u$ and $w$ be the row and the column of $\tau(x)$, and condition on the event that $x$ is kept, which has probability $\sigma^2$.
As in the proof of \cref{app:PI:lem5}, a label $y\neq x$ agrees with $x$ on at most one side, and it is kept with conditional probability $\sigma$ if it agrees with $x$ on one side and $\sigma^2$ otherwise.
In all cases this is at most $\sigma$.

We bound five conditional probabilities.
Firstly, by (c) fewer than $16\ell$ labels $y\neq x$ satisfy $L_{\tau(x),y}\neq0$.
The probability that one of them is kept is at most $16\ell\sigma\le1/16$.
If none of them is kept, then $x$ is the only kept label with a nonzero coefficient at $\tau(x)$.
Secondly, every edge of $\Gamma$ in the row $u$ is a cell $(u,w')$ with $L_{(u,w'),y}\neq0$ for a kept label $y$, that is, it comes from an element $(y,w')$ of $\mathcal I_u$ with $y$ kept.
So the degree of $u$ in $\Gamma$ is at most the number of elements of $\mathcal I_u$ with a kept label.
We divide these elements into three classes.
The elements with label $x$ are at most $\deg_{\mathrm{out}}(x)\le16\ell$ in number.
The elements whose label is not $x$ but agrees with $x$ on $S$ or on $T$ are at most $2\cdot16\ell\sqrt B\,m^\Delta$ in number by \cref{app:PI:lem7}, and each has a kept label with conditional probability $\sigma$.
The other elements are at most $\abs{\mathcal I_u}\le16\ell B$ in number, and each has a kept label with conditional probability $\sigma^2$.
Hence the conditional expectation of the degree of $u$ is at most
\[
16\ell+32\ell\sqrt B\,m^\Delta\sigma+16\ell B\sigma^2\ \le\ 16\ell+\frac{m^\Delta}8+\frac1{4096\,\ell}\ \le\ 18\ell m^\Delta ,
\]
because $m^\Delta\ge1$ and $\ell\ge1$.
Thirdly, the same computation for the column $w$, with $\mathcal I^w$, $\abs{\mathcal I^w}\le16\ell A$ and $\sqrt A\le\sqrt B$, gives the same bound $18\ell m^\Delta$ for the conditional expectation of its degree.
Put $\lambda=\ceil{288\ell m^\Delta}$.
By Markov's inequality each of the two degrees exceeds $\lambda$ with conditional probability at most $1/16$.
Fourthly and fifthly, the sets $[m]^S$ and $[m]^T$ have $\sqrt{AB}$ elements each, so given that $x$ is kept, $\abs{Y_1}$ and $\abs{Y_2}$ have conditional expectation at most $1+\sqrt{AB}\,\sigma\le1+\sqrt A\le2\sqrt A$.
With $\lambda_0=\ceil{32\sqrt A}$, each of them exceeds $\lambda_0$ with conditional probability at most $1/16$.

The five events have total conditional probability at most $5/16<1/2$.
If none of them occurs we call $x$ a candidate.
The expected number of candidates is at least
\[
\frac M2\cdot\sigma^2\cdot\frac12\ \ge\ \frac{AB}4\cdot\frac1{257^2\ell^2B}=\frac A{4\cdot257^2\ell^2} .
\]
We fix a choice of $Y_1$ and $Y_2$ with at least this number of candidates.
There is at least one candidate, so $\abs{Y_1},\abs{Y_2}\le\lambda_0\le33\sqrt A$.

The designated cell of a candidate is an edge of $\Gamma$, because the candidate is kept and has a nonzero coefficient at its designated cell, and both endpoints of this edge have degree at most $\lambda$.
By \cref{app:PI:lem4} these cells contain an induced matching of $\Gamma$ with
\[
t\ \ge\ \frac{A}{4\cdot257^2\ell^2\cdot2\lambda^2}\ \ge\ \frac{A}{8\cdot257^2\cdot289^2\,\ell^4m^{2\Delta}}
\]
edges, where we used $\lambda\le288\ell m^\Delta+1\le289\ell m^\Delta$.
Since $8\cdot257^2\cdot289^2=44{,}131{,}828{,}232<2^{40}\le m^{40}$, we get $t\ge A\ell^{-4}m^{-2\Delta-40}=A\ell^{-4}m^{-E_0}$.
Let $\mathcal X$ be the set of the candidates whose designated cells form the matching.
Distinct labels have distinct designated cells, so $\abs{\mathcal X}=t$.
Then $\mathcal X\subseteq Y_1\times Y_2$, and (i) holds.
Property (ii) holds because the labels of $\mathcal X$ are candidates.
For (iii), the cell $c$ is not an edge of $\Gamma$, because the matching is induced, so $L_{c,y}=0$ for every kept label $y$.

For the consequence, the entry of $L(H)$ at a cell $c$ is $\sum_{y\in Y_1\times Y_2}L_{c,y}H(y)$.
At $c=\tau(x)$ with $x\in\mathcal X$ it equals $L_{\tau(x),x}H(x)$ by (ii).
At the other cells of the submatrix it is zero by (iii).
\end{proof}

The theorem takes for both factors the indicators of the kept sets.

\begin{theorem}\label{app:PI:thm3}
Let $L\colon V\to k^{A\times B}$ be an invertible linear map over any field $k$, with $A\le B$ and $AB=M$, whose matrix has at most $\ell M$ nonzero entries, where $\ell\ge1$.
Let the supplied family be the full family of Walsh half-cuts, and put $\Delta=12\sqrt d+12$ and $E_0=2\Delta+40$.
For some Walsh half-cut there is a product $F$ of two $0/1$ tables at it with
\[
\rank L(F)\ \ge\ A\,\ell^{-4}m^{-E_0} .
\]
Hence every common-cut rank budget of $L$ satisfies $RB\ge\ell^{-4}m^{d-E_0}$, which is $m^{d-o(d)}$ when $\ell=m^{o(d)}$.
\end{theorem}

\begin{proof}
For the full family the number $\theta=12\sqrt d$ satisfies \eqref{eq:PI:theta}, and then $\theta+12=\Delta$.
Take $S\mid T$, $Y_1$, $Y_2$ and $\mathcal X$ from \cref{app:PI:lem8}, and $F=\one_{Y_1}\otimes\one_{Y_2}$.
By the last assertion of the lemma with $H=F$, the matrix $L(F)$ has a diagonal submatrix of size $t$ whose diagonal entries $L_{\tau(x),x}$ are nonzero.
So $\rank L(F)\ge t\ge A\ell^{-4}m^{-E_0}$ over the field $k$.
Then $R\ge A\ell^{-4}m^{-E_0}$ and $RB\ge AB\,\ell^{-4}m^{-E_0}=\ell^{-4}m^{d-E_0}$.
Since $E_0=24\sqrt d+64=o(d)$, the bound is $m^{d-o(d)}$ when $\log_m\ell=o(d)$.
\end{proof}

The theorem extends to two kinds of encodings that are not sparse themselves.

\begin{corollary}\label{app:PI:cor2}
Let $L$, $\ell$, $\Delta$ and $E_0$ be as in \cref{app:PI:thm3}.
\begin{enumerate}[label=(\roman*)]
\item Let $\Phi_i\in\GL(V_i)$ for every group $i$, let $P\in\GL_A(k)$ and $Q\in\GL_B(k)$, and consider the encoding $\mathcal L(F)=P\cdot L\bigl((\bigotimes_i\Phi_i)F\bigr)\cdot Q$.
For some Walsh half-cut there is a single product $F'$ at it with $\rank\mathcal L(F')\ge A\ell^{-4}m^{-E_0}$.
Its factors are arbitrary tables, not necessarily $0/1$ tables.
\item Let $L=L_r\cdots L_1$ be a product of invertible linear maps between spaces of dimension $M$, and suppose that every row of the matrix of $L_j$ has at most $s_j$ nonzero entries.
Then the matrix of $L$ has at most $(\prod_js_j)M$ nonzero entries, so \cref{app:PI:thm3} applies with $\ell=\prod_js_j$.
\end{enumerate}
\end{corollary}

\begin{proof}
(i) Let $F=f\otimes g$ be the product of \cref{app:PI:thm3} for $L$, at the half-cut $S\mid T$.
The inverse of $\bigotimes_i\Phi_i$ is $\bigotimes_i\Phi_i^{-1}$, and it sends $f\otimes g$ to
\[
F'=\Bigl(\bigl(\textstyle\bigotimes_{i\in S}\Phi_i^{-1}\bigr)f\Bigr)\otimes\Bigl(\bigl(\textstyle\bigotimes_{i\in T}\Phi_i^{-1}\bigr)g\Bigr),
\]
which is a single product at $S\mid T$.
Then $\mathcal L(F')=P\,L(F)\,Q$, and multiplication by invertible matrices does not change the rank.

(ii) A row of $L_jL_{j-1}\cdots L_1$ is a linear combination of at most $s_j$ rows of $L_{j-1}\cdots L_1$.
By induction on $j$, every row of $L_j\cdots L_1$ has at most $s_1\cdots s_j$ nonzero entries.
The matrix of $L$ has $M$ rows, so it has at most $(\prod_js_j)M$ nonzero entries.
\end{proof}

\begin{remark}\label{app:PI:rem3}
No bound on the fan-in or the fan-out of a single row or column is needed, and the nonzero entries at the designated cells need not be equal to $1$.
The theorem covers linear combinations of the coefficients with average sparsity $m^{o(d)}$, and not only bijections of the labels.
Products of sparse stages whose row sparsities multiply to $m^{o(d)}$ are included by \cref{app:PI:cor2}.
The theorem does not cover dense linear isomorphisms, for which \cref{sec:src:11.6.2} gives a weaker bound, implicit transforms whose coefficient maps are dense, transforms chosen after seeing the input, or algorithms that combine several rank probes and do not need a low common-cut rank in any of them.
It is not a lower bound for every algorithm for mixed-cut zero testing, and it gives no lower bound for a complexity class.
\end{remark}

\subsubsection{Dense corrections of low rank and reversible preconditioners}\label{sec:app:PI:precond}

The maps of \cref{app:PI:thm3} have sparse matrices.
We now allow two corrections that can make the matrix of the encoding dense.
The first is a linear map $D$ of small rank $s$, added to a sparse map $L$.
Its entries and the vectors in its range need not be sparse.
The second is an invertible operator $G$ on the coefficient space, applied before $L+D$.
We do not ask $G$ or its inverse to be sparse.
We ask that the inverse of $G$ be a sum of few products of operators across each supplied cut, in the following sense.
For a cut $P\mid Q$ of the groups, $\End(V)=\End(V_P)\otimes\End(V_Q)$, and we call the rank of an operator as an element of this tensor product its operator flattening rank at $P\mid Q$.
It is the rank of the matrix whose rows are indexed by the pairs $(x_P,y_P)$, whose columns are indexed by the pairs $(x_Q,y_Q)$, and whose entry is the matrix entry of the operator at the output label $x$ and the input label $y$.
An operator has operator flattening rank at most $r$ at $P\mid Q$ if and only if it is a sum of at most $r$ operators $\Phi\otimes\Psi$ with $\Phi\in\End(V_P)$ and $\Psi\in\End(V_Q)$.
A tensor product $\bigotimes_i\Phi_i$ of operators on the single groups has operator flattening rank one at every cut, and a sum of $N$ such tensor products has operator flattening rank at most $N$ at every cut.

The proof starts from the diagonal structure of \cref{app:PI:lem8} for the sparse map $L$, on an arbitrary family of $K$ half-cuts.
The products $g\otimes\one_{Y_2}$, with $g$ supported on $Y_1$, form a linear space on which $L$ is diagonal on a fixed set of $t$ cells, with each value $g(a)$ repeated on several diagonal cells.
The correction $D$ vanishes on a subspace of codimension at most $s$ of this space.
Unless $s$ is large, a vector of this subspace is nonzero on half of the diagonal, and for this vector $L+D$ acts as $L$.
If $s$ is large, then $A$ is small, and the trivial bound $BR\ge B$ is enough.
The preconditioner is removed by pulling the product back through $G$: the inverse of $G$ sends it to a sum of at most $r$ products at the same cut, and one of them must have an image of large rank.
The middle step needs the following lemma, which holds over every field, including fields of characteristic two.

\begin{lemma}\label{app:PI:lem9}
Let $Y$ be a finite set with nonnegative weights $w_y$, let $k$ be any field, and let $\mathcal A_0\subseteq k^Y$ be a linear subspace.
Call $y\in Y$ live if some vector of $\mathcal A_0$ has a nonzero coordinate at $y$.
Then some $h\in\mathcal A_0$ satisfies
\[
\sum_{y:\ h_y\neq0}w_y\ \ge\ \frac12\sum_{y\ \mathrm{live}}w_y .
\]
\end{lemma}

\begin{proof}
If $\mathcal A_0=0$ there is no live element and $h=0$ will do.
Otherwise choose a basis $b_1,\dots,b_e$ of $\mathcal A_0$, choose $c_1,\dots,c_e\in\{0,1\}\subseteq k$ independently and uniformly, and put $h=\sum_jc_jb_j$.
Let $y$ be live.
Some basis vector $b_j$ has a nonzero coordinate at $y$, since otherwise every vector of $\mathcal A_0$ would vanish at $y$.
Condition on all the $c_{j'}$ with $j'\neq j$.
Then $h_y=c_j(b_j)_y+\gamma$ for a fixed $\gamma\in k$.
The two values of $c_j$ give two values of $h_y$ that differ by $(b_j)_y\neq0$, so at most one of them is zero, and $\Pr[h_y\neq0]\ge1/2$.
Hence the expected total weight of the live $y$ with $h_y\neq0$ is at least half of the total live weight.
Some choice of the $c_j$ attains at least the expectation.
\end{proof}

\begin{theorem}\label{app:PI:thm4}
Let $\mathcal K$ be a supplied family of $K$ Walsh half-cuts, let $k$ be any field, and let $A\le B$ with $AB=M$.
Let $\mathcal L=(L+D)G\colon V\to k^{A\times B}$ be an isomorphism, where
\begin{enumerate}[label=(\alph*)]
\item $L\colon V\to k^{A\times B}$ is an invertible linear map whose matrix has at most $\ell M$ nonzero entries, with $\ell\ge1$;
\item $D\colon V\to k^{A\times B}$ is a linear map of rank at most $s$;
\item $G\colon V\to V$ is an invertible linear operator whose inverse has operator flattening rank at most $r\ge1$ at every half-cut of $\mathcal K$.
\end{enumerate}
Put $\Delta=12d/\sqrt K+12$, $E_0=2\Delta+40$ and $\rho=\ell^{-4}m^{-E_0}$.
There is a single product $F$ at a half-cut of $\mathcal K$ with
\begin{equation}\label{eq:PI:precond}
B\,\rank\mathcal L(F)\ \ge\ M\min\Bigl\{\frac{\rho}{4r},\ \frac{\rho^2}{66^2(s+1)^2}\Bigr\} .
\end{equation}
Consequently, if $K\to\infty$ and $\ell,s+1,r\le m^{o(d)}$, every common-cut rank budget of $\mathcal L$ satisfies $BR\ge m^{d-o(d)}$.
\end{theorem}

\begin{proof}
The number $\theta=12d/\sqrt K$ satisfies \eqref{eq:PI:theta}, and $\theta+12=\Delta$.
\Cref{app:PI:lem8}, applied to $L$ and $\mathcal K$, gives a half-cut $S\mid T$ of $\mathcal K$, sets $Y_1\subseteq[m]^S$ and $Y_2\subseteq[m]^T$ with $\abs{Y_1},\abs{Y_2}\le33\sqrt A$, and a set $\mathcal X\subseteq Y_1\times Y_2$ of $t\ge A\ell^{-4}m^{-E_0}=\rho A$ labels.
For $a\in Y_1$ let $w_a$ be the number of labels $x\in\mathcal X$ with $x_S=a$.
Then $\sum_aw_a=t$.
The labels of $\mathcal X$ with $x_S=a$ are distinct pairs $(a,b)$ with $b\in Y_2$, so $w_a\le\abs{Y_2}\le33\sqrt A$.
Let $\mathcal A$ be the space of the products $g\otimes\one_{Y_2}$, where $g\in V_S$ vanishes outside $Y_1$.
Since $Y_2$ is not empty, $g\mapsto g\otimes\one_{Y_2}$ is injective, and we identify $\mathcal A$ with $k^{Y_1}$.
By \cref{app:PI:lem8}, for $H=g\otimes\one_{Y_2}$ the submatrix of $L(H)$ on the rows and the columns of the cells $\tau(x)$, $x\in\mathcal X$, is diagonal with the entries $L_{\tau(x),x}g(x_S)$, and $L_{\tau(x),x}\neq0$.
So
\begin{equation}\label{eq:PI:weighted-diagonal}
\rank L(g\otimes\one_{Y_2})\ \ge\ \sum_{a:\ g(a)\neq0}w_a .
\end{equation}

Suppose first that $s\le\rho\sqrt A/66$.
Let $\mathcal A_0$ be the set of $g\in k^{Y_1}$ with $D(g\otimes\one_{Y_2})=0$.
It is the kernel of a linear map of rank at most $s$, so its codimension in $k^{Y_1}$ is at most $s$.
If $a\in Y_1$ is not live for $\mathcal A_0$, the coordinate functional $g\mapsto g(a)$ vanishes on $\mathcal A_0$, so it lies in the annihilator of $\mathcal A_0$, which has dimension at most $s$.
Distinct coordinate functionals are linearly independent, so at most $s$ elements of $Y_1$ are not live.
Their total weight is at most $33s\sqrt A\le\rho A/2\le t/2$, and so the live weight is at least $t/2$.
By \cref{app:PI:lem9} there is $g\in\mathcal A_0$ with $\sum_{a:\ g(a)\neq0}w_a\ge t/4$.
Put $H=g\otimes\one_{Y_2}$.
Then $D(H)=0$, so $(L+D)(H)=L(H)$, and by \eqref{eq:PI:weighted-diagonal}
\[
\rank(L+D)(H)\ \ge\ t/4\ \ge\ \rho A/4 .
\]
Now we remove $G$.
By (c), $G^{-1}=\sum_{j=1}^{r'}\Phi_j\otimes\Psi_j$ with $r'\le r$, $\Phi_j\in\End(V_S)$ and $\Psi_j\in\End(V_T)$.
Since $H=g\otimes\one_{Y_2}$,
\[
G^{-1}H=\sum_{j=1}^{r'}(\Phi_jg)\otimes(\Psi_j\one_{Y_2}) ,
\]
which is a sum of at most $r$ single products $F_j=(\Phi_jg)\otimes(\Psi_j\one_{Y_2})$ at $S\mid T$.
Their images add up to $\mathcal L(G^{-1}H)=(L+D)(GG^{-1}H)=(L+D)(H)$.
By the subadditivity of the rank, some $j$ has $\rank\mathcal L(F_j)\ge\rank(L+D)(H)/r\ge\rho A/(4r)$.
Then $B\rank\mathcal L(F_j)\ge\rho AB/(4r)=M\rho/(4r)$, which is the first entry of \eqref{eq:PI:precond}.

Suppose now that $s>\rho\sqrt A/66$.
Then $\sqrt A<66s/\rho$, so $A<66^2s^2/\rho^2\le66^2(s+1)^2/\rho^2$.
Take any nonzero single product $F$ at a half-cut of $\mathcal K$, for instance the constant tensor $1$.
Since $\mathcal L$ is an isomorphism, $\mathcal L(F)\neq0$, so $\rank\mathcal L(F)\ge1$ and
\[
B\rank\mathcal L(F)\ \ge\ B=\frac MA\ >\ \frac{M\rho^2}{66^2(s+1)^2} ,
\]
which is the second entry of \eqref{eq:PI:precond}.
In both cases \eqref{eq:PI:precond} holds.
For $s=0$ the first case always applies.

For the consequence, if $K\to\infty$ then $\Delta=12d/\sqrt K+12=o(d)$ and $E_0=o(d)$.
If moreover $\log_m\ell$, $\log_m(s+1)$ and $\log_mr$ are $o(d)$, then $\rho=m^{-o(d)}$, and both entries of the minimum in \eqref{eq:PI:precond} are $m^{d-o(d)}$.
Since $R\ge\rank\mathcal L(F)$, we get $BR\ge m^{d-o(d)}$.
\end{proof}

The theorem gives a necessary condition on any encoding of this form that achieves a saving: the inverse of the preconditioner must have large operator flattening rank at all but a bounded number of the Walsh half-cuts.

\begin{corollary}\label{app:PI:cor3}
Fix $0<\gamma<\epsilon$.
For every $d$ let $\mathcal L_d=(L_d+D_d)G_d$ be an isomorphism as in \cref{app:PI:thm4}, where only (a) and (b) are assumed, with an average sparsity $\ell_d$ and a rank bound $s_d$ satisfying $\ell_d,s_d+1\le m^{o(d)}$, and where $G_d$ is any invertible operator.
Suppose that $B\rank\mathcal L_d(F)\le m^{(1-\epsilon)d}$ for every single product $F$ at every Walsh half-cut.
Then there is a constant $K_0$, depending only on $\epsilon$ and $\gamma$, such that for all sufficiently large $d$ fewer than $K_0$ Walsh half-cuts have the property that $G_d^{-1}$ has operator flattening rank at most $m^{\gamma d}$ there.
\end{corollary}

\begin{proof}
Choose $K_0$ with $48/\sqrt{K_0}<\epsilon-\gamma$.
Suppose that for some $d$ at least $K_0$ Walsh half-cuts have the property, and let $\mathcal K$ be the family of all of them, so that $K\ge K_0$.
\Cref{app:PI:thm4}, with $r=m^{\gamma d}$, gives a single product $F$ at a Walsh half-cut with $B\rank\mathcal L_d(F)\ge M\min\{\rho/(4r),\rho^2/(66^2(s_d+1)^2)\}$, where $\rho=\ell_d^{-4}m^{-E_0}$ and $E_0=24d/\sqrt K+64\le24d/\sqrt{K_0}+64$.
We compare the exponents of $m$ with $(1-\epsilon)d$.
The first entry of the minimum is
\[
M\frac{\rho}{4r}=m^{\,d-E_0-4\log_m\ell_d-\log_m4-\gamma d}\ \ge\ m^{\,d-24d/\sqrt{K_0}-\gamma d-o(d)} ,
\]
because $64+\log_m4\le66$ and $\log_m\ell_d=o(d)$.
Since $24/\sqrt{K_0}<(\epsilon-\gamma)/2$, its exponent is at least $d-(\epsilon+\gamma)d/2-o(d)$, which exceeds $(1-\epsilon)d$ for large $d$, because $(\epsilon+\gamma)/2<\epsilon$.
The second entry is
\[
\frac{M\rho^2}{66^2(s_d+1)^2}=m^{\,d-2E_0-8\log_m\ell_d-2\log_m66-2\log_m(s_d+1)}\ \ge\ m^{\,d-48d/\sqrt{K_0}-o(d)} ,
\]
and since $48/\sqrt{K_0}<\epsilon-\gamma$, its exponent is at least $(1-\epsilon)d+\gamma d-o(d)$, which exceeds $(1-\epsilon)d$ for large $d$.
The meaning of large depends only on $\epsilon$, $\gamma$ and the functions $o(d)$ in the hypothesis, and not on $K$.
So for all large $d$ the product $F$ violates the assumed budget $m^{(1-\epsilon)d}$, and fewer than $K_0$ half-cuts can have the property.
\end{proof}

\begin{remark}\label{app:PI:rem4}
Local changes of basis in the groups give $r=1$, and so they do not restore a saving.
Neither does a dense correction of rank $m^{o(d)}$, for instance a sum of $m^{o(d)}$ dense updates of rank one, nor an inverse $G^{-1}$ that is a sum of $m^{o(d)}$ tensor products of operators on the single groups.
The hypothesis concerns the inverse of $G$, because the proof pulls the input back through $G^{-1}$, and the operator flattening rank of $G$ itself does not control this pullback.
The ordinary rank of $D$ and the operator flattening rank of $G^{-1}$ are different notions, and neither a correction of small ordinary rank nor a preconditioner of small operator flattening rank makes the matrix of $\mathcal L$ sparse; this matrix may have a positive fraction of nonzero entries.
The bound also holds after changes of basis of the rows and of the columns of the output, which do not change ranks.
The proof works over every field.
\Cref{app:PI:thm4} is a barrier for this kind of rank certificate and not a lower bound for mixed-cut zero testing.
Sketches that are not invertible, reversible encodings whose inverses have large operator flattening rank at almost all supplied cuts, and algorithms that do not need a global low rank are outside its scope.
\end{remark}

\subsection{One input against a menu of encodings}\label{sec:app:PI:menu}

The theorems of \cref{app:PI:neardense} construct, for each encoding, its own adversarial product.
An algorithm might instead fix a list of encodings in advance, which we call a menu, and use the encoding that is best for the given input.
We show that this does not help for menus of bijections of the labels or of sparse invertible linear maps.
One nonzero input, a sum of at most $J$ single products at Walsh half-cuts where $J$ is the size of the menu, has a large rank budget in every encoding of the menu at the same time.
The menu may be very large.
It is enough that $\ln(J+1)\le m^E/64$, where $E$ is of order $\sqrt d$ for bijections and of order $\sqrt d+\log_m\Lambda$ for maps with at most $\Lambda M$ nonzero entries, so that menus of size polynomial in $m$ and $d$ are included once $d$ is large.
In this subsection the coefficient field is a prime field $\F_p$.

The construction uses the freedom that \cref{app:PI:lem5,app:PI:lem8} leave in the first factor.
For one encoding, a first factor $g$ supported on $Y_1$ gives an image with a diagonal submatrix whose entries are the values $g(a)$, up to nonzero scalars, each value repeated on $w_a$ diagonal cells.
We take $g$ from a random linear code, so that every nonzero codeword is nonzero on a large weighted part of $Y_1$.
The input is a sum of one random codeword product for each encoding.
In one encoding the input is its own codeword product plus a sum of other terms.
At most one choice of its own codeword can bring the rank of the image down, because the difference of two such choices is a nonzero codeword product, whose image has large rank.

The random code needs a standard tail bound for sums of independent bounded variables.

\begin{lemma}\label{app:PI:lem10}
Let $Z_1,\dots,Z_n$ be independent random variables with $Z_a\in[0,w_a]$, for real numbers $w_a>0$.
For every $s\ge0$,
\[
\Pr\Bigl[\sum_aZ_a\le\mathbb E\sum_aZ_a-s\Bigr]\ \le\ \exp\Bigl(-\frac{2s^2}{\sum_aw_a^2}\Bigr) .
\]
\end{lemma}

\begin{proof}
Fix $a$, put $\mu_a=\mathbb EZ_a$, and let $\psi_a(\lambda)=\ln\mathbb E\,e^{\lambda(Z_a-\mu_a)}$ for real $\lambda$.
Then $\psi_a(0)=0$ and $\psi_a'(0)=0$.
The second derivative $\psi_a''(\lambda)$ is the variance of $Z_a$ under the distribution whose density with respect to the distribution of $Z_a$ is proportional to $e^{\lambda Z_a}$.
This distribution is supported in $[0,w_a]$.
A distribution on $[0,w_a]$ has variance at most its mean squared distance from the midpoint $w_a/2$, which is at most $w_a^2/4$.
By Taylor's formula with remainder, $\psi_a(\lambda)\le\lambda^2w_a^2/8$ for every real $\lambda$.
For $\lambda>0$, Markov's inequality for $e^{-\lambda\sum_a(Z_a-\mu_a)}$ and the independence of the $Z_a$ give
\[
\Pr\Bigl[\sum_a(Z_a-\mu_a)\le-s\Bigr]\le e^{-\lambda s}\prod_a\mathbb E\,e^{-\lambda(Z_a-\mu_a)}=e^{-\lambda s}\prod_ae^{\psi_a(-\lambda)}\le\exp\Bigl(-\lambda s+\frac{\lambda^2}8\sum_aw_a^2\Bigr) .
\]
For $s>0$ we take $\lambda=4s/\sum_aw_a^2$, and the right side becomes $\exp(-2s^2/\sum_aw_a^2)$.
For $s=0$ the bound is $1$.
\end{proof}

The code is a set of first factors whose nonzero members are nonzero on a quarter of the total weight.

\begin{lemma}\label{app:PI:lem11}
Let $p$ be a prime, let $Y$ be a finite set, and let $w_a$, $a\in Y$, be nonnegative integers with sum $t>0$ and maximum $W$.
Let $k\ge1$ be an integer with $k\ln p\le t/(16W)$.
There are vectors $g_a\in\F_p^k$, $a\in Y$, such that every nonzero $c\in\F_p^k$ satisfies
\[
\sum_{a:\ g_a\cdot c\neq0}w_a\ \ge\ t/4 .
\]
\end{lemma}

\begin{proof}
Choose the vectors $g_a$ independently and uniformly in $\F_p^k$, and fix a nonzero $c\in\F_p^k$.
For each $a$ the scalar $g_a\cdot c$ is uniform in $\F_p$, so it is nonzero with probability $1-1/p\ge1/2$, and these events are independent for different $a$.
For the $a$ with $w_a>0$ let $Z_a$ be $w_a$ if $g_a\cdot c\neq0$ and $0$ otherwise.
Then $Z_a\in[0,w_a]$ and $\mathbb E\sum_aZ_a\ge t/2$.
If $\sum_aZ_a<t/4$, then $\sum_aZ_a\le\mathbb E\sum_aZ_a-t/4$.
By \cref{app:PI:lem10} with $s=t/4$, and since $\sum_aw_a^2\le W\sum_aw_a=Wt$,
\[
\Pr\Bigl[\sum_aZ_a<\frac t4\Bigr]\ \le\ \exp\Bigl(-\frac{2(t/4)^2}{Wt}\Bigr)=\exp\Bigl(-\frac t{8W}\Bigr) .
\]
There are $p^k-1$ nonzero vectors $c$.
So the probability that some nonzero $c$ has $\sum_{a:\ g_a\cdot c\neq0}w_a<t/4$ is less than
\[
p^k\exp\Bigl(-\frac t{8W}\Bigr)=\exp\Bigl(k\ln p-\frac t{8W}\Bigr)\le\exp\Bigl(-\frac t{16W}\Bigr)\le1 .
\]
Hence some choice of the vectors $g_a$ has the required property for every nonzero $c$.
\end{proof}

The next lemma combines codes for several encodings into one input.

\begin{lemma}\label{app:PI:lem12}
Let $p$ be a prime, let $X$ be a finite-dimensional vector space over $\F_p$, and let $J'\ge1$.
For $j=1,\dots,J'$ let $\varphi_j\colon X\to\F_p^{A_j\times B_j}$ be a linear map, and let $\mathcal C_j\subseteq X$ be a subspace of dimension $k_j\ge1$ such that $\rank\varphi_j(c)\ge\rho_j$ for every nonzero $c\in\mathcal C_j$.
If $\sum_jp^{-k_j}<1$, there are $c_j\in\mathcal C_j$ such that $F=c_1+\dots+c_{J'}$ satisfies $\rank\varphi_j(F)\ge\rho_j/2$ for every $j$.
\end{lemma}

\begin{proof}
Choose each $c_j$ uniformly in $\mathcal C_j$, independently.
Fix $j$, condition on the $c_i$ with $i\neq j$, and put $F_0=\sum_{i\neq j}c_i$.
Suppose that two distinct $c,c'\in\mathcal C_j$ both satisfy $\rank\varphi_j(F_0+c)<\rho_j/2$ and $\rank\varphi_j(F_0+c')<\rho_j/2$.
Then $\varphi_j(c-c')=\varphi_j(F_0+c)-\varphi_j(F_0+c')$ has rank less than $\rho_j$, by the subadditivity of the rank, while $c-c'$ is a nonzero element of $\mathcal C_j$.
This is impossible.
So at most one value of $c_j$ gives $\rank\varphi_j(F)<\rho_j/2$, and the conditional probability of this event is at most $p^{-k_j}$.
The unconditional probability is then also at most $p^{-k_j}$.
The probability that the bound fails for some $j$ is at most $\sum_jp^{-k_j}<1$, so some choice of the $c_j$ satisfies all the bounds.
\end{proof}

For menus of bijections of the labels the statement is the following.

\begin{theorem}\label{app:PI:thm5}
Fix a prime $p$.
Let $\tau_1,\dots,\tau_J$, with $J\ge1$, be bijections from $[m]^d$ onto the cells of rectangles $[A_j]\times[B_j]$, with $A_j\le B_j$ and $A_jB_j=M$, fixed in advance.
Put $\Delta=12\sqrt d+6$ and $E=2\Delta+30$, and assume
\[
\ln(J+1)\le m^E/64\qquad\text{and}\qquad m^E\ge64\ln p .
\]
The second condition holds once $d$ is large in terms of $p$.
Then there is a nonzero tensor $F$ over $\F_p$ that is a sum of at most $J$ single products at Walsh half-cuts and satisfies, for every $j$,
\[
B_j\rank F_{\tau_j}\ \ge\ m^{d-4E-O(1)} .
\]
When $d$ grows, this includes every menu whose size is polynomial in $m$ and $d$, and much larger menus.
\end{theorem}

\begin{proof}
Call the encoding $j$ high if $A_j\ge m^{4E}$, and low otherwise.
For a low encoding every nonzero tensor $F$ has $F_{\tau_j}\neq0$, because $\tau_j$ is a bijection, so $\rank F_{\tau_j}\ge1$ and
\[
B_j\rank F_{\tau_j}\ \ge\ B_j=M/A_j>m^{d-4E} .
\]
If there is no high encoding, the constant tensor $1$, which is a single product at every half-cut, satisfies the theorem.

Let $j$ be a high encoding.
\Cref{app:PI:lem5} for $\tau_j$ gives a Walsh half-cut $S_j\mid T_j$, sets $Y_{1,j}$ and $Y_{2,j}$ with $\abs{Y_{2,j}}\le33\sqrt{A_j}$, and a set $\mathcal X_j$ of $t_j\ge A_j/(67600\,m^{2\Delta})$ labels.
As in the proof of \cref{app:PI:thm2}, $t_j\ge A_jm^{-E}$.
For $a\in Y_{1,j}$ let $w_{j,a}$ be the number of labels $x\in\mathcal X_j$ with $x_{S_j}=a$, and let $W_j$ be the largest of these numbers.
Then $\sum_aw_{j,a}=t_j$.
The labels of $\mathcal X_j$ with $x_{S_j}=a$ are distinct pairs $(a,b)$ with $b\in Y_{2,j}$, so $W_j\le\abs{Y_{2,j}}\le33\sqrt{A_j}$.
Since $67600\cdot33=2{,}230{,}800<2^{30}\le m^{30}$, we get
\[
\frac{t_j}{W_j}\ \ge\ \frac{\sqrt{A_j}}{67600\cdot33\,m^{2\Delta}}\ \ge\ \sqrt{A_j}\,m^{-E}\ \ge\ m^{E} ,
\]
where the last step uses $\sqrt{A_j}\ge m^{2E}$.
Put $k_j=\floor{t_j/(16W_j\ln p)}$.
Then $k_j\ln p\le t_j/(16W_j)$, and
\[
k_j\ln p\ \ge\ \frac{t_j}{16W_j}-\ln p\ \ge\ \frac{m^E}{16}-\frac{m^E}{64}=\frac{3m^E}{64} ,
\]
by the assumption $m^E\ge64\ln p$.
In particular $k_j\ge3$.
By \cref{app:PI:lem11} there are vectors $g_{j,a}\in\F_p^{k_j}$, $a\in Y_{1,j}$, such that $\sum_{a:\ g_{j,a}\cdot c\neq0}w_{j,a}\ge t_j/4$ for every nonzero $c\in\F_p^{k_j}$.
For $a\in[m]^{S_j}$ let $\delta_a$ be the table on $[m]^{S_j}$ with the single entry $1$ at $a$.
Let $\mathcal C_j$ be the set of the single products
\[
\Bigl(\sum_{a\in Y_{1,j}}(g_{j,a}\cdot c)\,\delta_a\Bigr)\otimes\one_{Y_{2,j}},\qquad c\in\F_p^{k_j},
\]
at the half-cut $S_j\mid T_j$.
By the last assertion of \cref{app:PI:lem5}, the reencoding by $\tau_j$ of the product with parameter $c$ has a diagonal submatrix with the entries $g_{j,x_{S_j}}\cdot c$, $x\in\mathcal X_j$.
So its rank is at least $\sum_{a:\ g_{j,a}\cdot c\neq0}w_{j,a}\ge t_j/4$ when $c\neq0$.
In particular the linear map from $c$ to the product is injective, $\mathcal C_j$ is a subspace of dimension $k_j$, and every nonzero element of $\mathcal C_j$ has a reencoding by $\tau_j$ of rank at least $t_j/4$.

Apply \cref{app:PI:lem12} to the high encodings, with $\varphi_j(F)=F_{\tau_j}$ and $\rho_j=t_j/4$.
Since $k_j\ln p\ge3m^E/64>\ln(J+1)$, we have $p^{-k_j}<1/(J+1)$, and the sum over at most $J$ high encodings is less than $J/(J+1)<1$.
So there is a tensor $F$, the sum of one element of $\mathcal C_j$ for each high encoding $j$, with $\rank F_{\tau_j}\ge t_j/8\ge A_jm^{-E}/8$ for every high $j$.
Then $B_j\rank F_{\tau_j}\ge Mm^{-E}/8\ge m^{d-4E}$, because $m^{3E}\ge8$.
In particular $F\neq0$, so the low encodings satisfy the bound shown at the beginning.
The tensor $F$ is a sum of at most $J$ single products at Walsh half-cuts, and every encoding of the menu satisfies $B_j\rank F_{\tau_j}\ge m^{d-4E}$.

If $J$ is at most a fixed polynomial in $m$ and $d$, then $\ln(J+1)=O(\ln m+\ln d)$, while $m^E/64\ge m^{24\sqrt d}\ge1+24\sqrt d\ln m$.
So the first condition holds once $d$ is large.
\end{proof}

The same argument works for sparse invertible linear maps, with \cref{app:PI:lem8} in place of \cref{app:PI:lem5}.

\begin{theorem}\label{app:PI:thm6}
Fix a prime $p$.
Let $L_1,\dots,L_J$, with $J\ge1$, be invertible linear maps over $\F_p$ from $V$ to $\F_p^{A_j\times B_j}$, with $A_j\le B_j$ and $A_jB_j=M$, fixed in advance, whose matrices have at most $\Lambda M$ nonzero entries each, where $\Lambda\ge1$.
Put $\Delta=12\sqrt d+12$ and
\[
E=2\Delta+50+4\log_m\Lambda .
\]
If $\ln(J+1)\le m^E/64$ and $m^E\ge64\ln p$, there is a nonzero tensor $F$ over $\F_p$ that is a sum of at most $J$ single products at Walsh half-cuts and satisfies $B_j\rank L_j(F)\ge m^{d-4E-O(1)}$ for every $j$.
In particular, if $\Lambda=m^{o(d)}$ and $J$ is polynomial in $m$ and $d$, the same input gives $B_j\rank L_j(F)\ge m^{d-o(d)}$ for all $j$, over the fixed prime field.
\end{theorem}

\begin{proof}
We follow the proof of \cref{app:PI:thm5}.
A low encoding, with $A_j<m^{4E}$, satisfies $B_j\rank L_j(F)\ge B_j>m^{d-4E}$ for every nonzero $F$, because $L_j$ is invertible.
If there is no high encoding, the constant tensor $1$ satisfies the theorem.

Let $j$ be a high encoding, with $A_j\ge m^{4E}$, and let $\ell_j\le\Lambda$ be the average sparsity of $L_j$.
\Cref{app:PI:lem8}, applied to $L_j$ with the full family and $\theta=12\sqrt d$, so that $\theta+12=\Delta$, gives a Walsh half-cut $S_j\mid T_j$, a bijection $\tau_j$ with $(L_j)_{\tau_j(x),x}\neq0$ for all $x$, sets $Y_{1,j}$ and $Y_{2,j}$ with $\abs{Y_{2,j}}\le33\sqrt{A_j}$, and a set $\mathcal X_j$ of
\[
t_j\ \ge\ A_j\,\ell_j^{-4}m^{-2\Delta-40}\ \ge\ A_j\,\Lambda^{-4}m^{-2\Delta-40}
\]
labels.
Define $w_{j,a}$ and $W_j\le33\sqrt{A_j}$ as before.
Since $33<2^{10}\le m^{10}$ and $\Lambda^4=m^{4\log_m\Lambda}$,
\[
\frac{t_j}{W_j}\ \ge\ \frac{\sqrt{A_j}}{33\,\Lambda^4m^{2\Delta+40}}\ \ge\ \sqrt{A_j}\,m^{-E}\ \ge\ m^E\qquad\text{and}\qquad t_j\ \ge\ A_jm^{-E} .
\]
The rest is as in the proof of \cref{app:PI:thm5}.
We put $k_j=\floor{t_j/(16W_j\ln p)}$, so that $3m^E/64\le k_j\ln p\le t_j/(16W_j)$, take the vectors $g_{j,a}$ of \cref{app:PI:lem11}, and let $\mathcal C_j$ be the space of the products $\bigl(\sum_a(g_{j,a}\cdot c)\delta_a\bigr)\otimes\one_{Y_{2,j}}$.
By the last assertion of \cref{app:PI:lem8}, the image under $L_j$ of the product with parameter $c$ has a diagonal submatrix with the entries $(L_j)_{\tau_j(x),x}\,(g_{j,x_{S_j}}\cdot c)$, $x\in\mathcal X_j$.
These entries are nonzero scalar multiples of the code values, so the rank of the image is at least $\sum_{a:\ g_{j,a}\cdot c\neq0}w_{j,a}\ge t_j/4$ for $c\neq0$, and $\dim\mathcal C_j=k_j$.
\Cref{app:PI:lem12} with $\varphi_j=L_j$ and $\rho_j=t_j/4$ gives a sum $F$ of one element of $\mathcal C_j$ for each high encoding, with $\rank L_j(F)\ge t_j/8\ge A_jm^{-E}/8$.
Hence $B_j\rank L_j(F)\ge Mm^{-E}/8\ge m^{d-4E}$ for the high encodings, $F\neq0$, and the low encodings satisfy the bound as well.

If $\Lambda=m^{o(d)}$, then $E=24\sqrt d+74+4\log_m\Lambda=o(d)$, so $m^{d-4E}=m^{d-o(d)}$.
Since $E\ge24\sqrt d$, a menu of size polynomial in $m$ and $d$ satisfies $\ln(J+1)\le m^E/64$ once $d$ is large, as in the proof of \cref{app:PI:thm5}, and $m^E\ge64\ln p$ holds once $d$ is large.
\end{proof}

\begin{remark}\label{app:PI:rem5}
These theorems rule out a menu of polynomially many encodings, fixed in advance, as a way to obtain a saving in the common-cut rank budget by choosing the best encoding after seeing the input.
They do not rule out an encoding chosen freely after seeing the input, a scheme that combines several probe spaces without requiring small rank in any one of them, or other algorithms for mixed-cut zero testing.
The number of terms of the constructed input grows with the size of the menu, and this is part of the statements.
The proofs show the bound $m^{d-4E}$ for every encoding of the menu.
\end{remark}

\subsection{Arbitrary dense maps and the scope of the barriers}\label{sec:app:PI:scope}

For an arbitrary dense map none of the structure used in \cref{app:PI:neardense} is available.
There is no bijection along which the coefficients of a few labels dominate, and a product cannot be isolated on a diagonal of its image.
The bound for this case is proved in full in \cref{sec:src:11.6.2}, and we do not repeat it here.
For every surjective linear map $L\colon V\to k^{A\times B}$ with $1\le A\le B$ and a supplied family of $K$ half-cuts, \cref{src:11.6:thm3} gives
\[
BR\ \ge\ \min\Bigl\{\frac{AB}{2K\nu^2},\ \frac{B^{3/2}}{12\,\nu^2m^{\Delta}}\Bigr\},\qquad\Delta=6d/\sqrt K+3 ,
\]
where $\nu=1$ over an infinite field and $\nu=\ceil{\log_q(A+1)}$ over $\F_q$.
For isomorphisms and $K\to\infty$, \cref{src:11.6:cor4} turns this into $BR\ge m^{3d/4-o(d)}$, and into $BR\ge m^{d-o(d)}$ when the shorter side is at most $m^{d/3+o(d)}$.
In place of induced matchings, the proof uses a second-order expansion of the rank condition on a pencil of products, \cref{src:11.6:lem5}, and a bound on the dimension of a linear space of tensors whose flattening ranks are small at all supplied cuts, \cref{src:11.6:cor2}.

We can now compare the two kinds of bounds, as \cref{src:11.6:rem1} does.
Every encoding of the four classes of \cref{app:PI:neardense} is an isomorphism, so \cref{src:11.6:cor4} applies to it, and for a balanced rectangle it gives the lower bound $m^{3d/4-o(d)}$.
The theorems of \cref{app:PI:neardense} give $m^{d-o(d)}$ for these classes: \cref{app:PI:cor1,app:PI:thm2} for linear reencodings of the digits and for bijections of the labels, \cref{app:PI:thm3} for invertible maps of average sparsity $m^{o(d)}$, and \cref{app:PI:thm4} for the maps $(L+D)G$ when $K\to\infty$ and $\ell,s+1,r\le m^{o(d)}$.
On these structured encodings the bound of \cref{src:11.6:thm3} is therefore weaker than the near-dense bounds.
For a balanced dense isomorphism without such structure no near-dense bound is known, and a saving smaller than a quarter of the exponent $d$ is not excluded.

\begin{remark}\label{app:PI:rem6}
All the encodings of this appendix are reversible: they are bijections of the labels or linear isomorphisms.
The only exception in \cref{sec:src:11.6} is the class of surjective maps allowed in \cref{src:11.6:thm3}.
All of them send the coefficient array to one common output matrix, and the certificate is a bound on the rank of this matrix.
A zero test needs neither property.
A linear sketch only has to be nonzero on every nonzero input of the class, and it may have a small output space and no matrix shape.
Such sketches are treated in \cref{sec:src:11.7,sec:src:11.8}.
None of the results of this appendix is a lower bound for mixed-cut zero testing.
Each is a barrier for one kind of certificate: a bound on the common-cut rank budget of an encoding chosen in advance, or of the encodings of a menu chosen in advance.
\end{remark}

\begin{remark}\label{app:PI:rem7}
The identities and inequalities used in this appendix were also checked by exact computation on finite examples, with programs of the certificate archive.
The proofs above are symbolic and do not use these checks, and the checks do not establish any of the asymptotic statements.
\begin{enumerate}[label=(\roman*)]
\item For \cref{app:PI:thm1,app:PI:cor1}, the program \texttt{30\_\allowbreak round75\_\allowbreak sources/\allowbreak continuation\_\allowbreak round75\_\allowbreak linear\_\allowbreak reencoding\_\allowbreak barrier.py} constructs the nonzero term of the Laplace expansion, searches the three-point grid of \cref{app:PI:lem1}, computes the whole indicator tensor after the reencoding, and computes its rank in the coefficient field.
It treated 140 random invertible maps, cuts and partitions, with label fields of orders $2$, $3$, $5$ and coefficient primes $2$, $3$, $5$, $7$, and it checked 231 choices of the parameters and 14,822 coefficients.
It also checked 640 instances of the Walsh mass identity and of the Parseval identity of the proof of \cref{app:PI:cor1}, with doubled integral weights and without floating point arithmetic.
\item For \cref{app:PI:thm2}, the program \texttt{30\_\allowbreak round76\_\allowbreak sources/\allowbreak continuation\_\allowbreak round76\_\allowbreak nonlinear\_\allowbreak reencoding\_\allowbreak barrier.py} generated 32 random bijections, including unbalanced rectangles and rectangles with one side of length one.
It checked 96,096 likelihood ratios and fiber counts in rational arithmetic, 7,824 conditional degrees, and 384 greedy induced matchings together with their ranks over the primes $2$, $3$, $5$, on 37,551 matrix entries.
In small cases it summed the second distribution of the proof of \cref{app:PI:lem2}(iii) over the whole grid to confirm that its total mass is one.
Its Walsh sums and Parseval checks use floating point logarithms, and they serve only as a supplementary check.
\item For \cref{app:PI:lem6,app:PI:lem8} and \cref{app:PI:thm3}, the program \texttt{30\_\allowbreak round77\_\allowbreak sources/\allowbreak continuation\_\allowbreak round77\_\allowbreak sparse\_\allowbreak linear\_\allowbreak barrier.py} generated 18 invertible sparse maps over the primes $2$, $3$, $5$ by elementary row operations, found designated bijections in their supports, and checked the comparison of \cref{app:PI:lem6}(ii) by exact rational counts.
It checked 49,992 incidence ratios and fiber counts, 4,236 conditional degrees, 2,118 bounds on the contributions of other labels at designated cells, and 288 induced matchings together with the ranks of the images, on 24,245 matrix entries.
In these small examples the half-labels are kept with a larger probability than in the proof, so that the events of the proof occur.
\item For \cref{app:PI:thm4}, the program \texttt{30\_\allowbreak round78\_\allowbreak sources/\allowbreak continuation\_\allowbreak round78\_\allowbreak dense\_\allowbreak preconditioning\_\allowbreak audit.py} constructed 24 examples over the primes $2$, $3$, $5$, $7$, with weighted diagonals of unique contributions, dense nilpotent corrections of rank one, and inverse preconditioners that are sums of two products at the chosen cut.
It searched all the binary combinations of a basis of the subspace $\mathcal A_0$ of the proof, and it checked the weighted diagonal bound and the ranks of the images, on 15,282 matrix entries, including the pullback through the inverse operator and the subadditivity of the rank.
\end{enumerate}
The checks of the identities of \cref{sec:src:11.6} are described in \cref{src:11.6:rem2}.
\end{remark}

\section{Counting with an implicit domain, and reachable coefficient operators: complete proofs}\label{sec:app:PJ}

This appendix completes two parts of the main text.

The first part concerns the counting algorithm of \cref{src:13.5}.
That algorithm counts, with weights, the nonzero entries of a table that has a separated integer factorization.
The first extension in \cref{src:13.3:rem1} restricts the pairs of half assignments to the common zeros of bilinear conditions over $\F_2$.
The remark states that the extended algorithm saves a factor $2^{\Omega(n/\log n)}$ when the table takes at most $c'_\epsilon n/\log^2 n$ values outside at most $2^{(1-\epsilon)n}$ exceptional pairs, and it leaves out the rule that stops the recursion once the remaining rectangle is too small for the counts of \cref{src:6.3}.
\Cref{sec:app:PJ:domain} states this rule and proves the saving; the result is \cref{app:PJ:stopping}.

The second part concerns \cref{sec:src:12}.
Most of the proofs of that section are complete in the main text.
Where a proof leaves out a computation, a case or an explicit bound, \cref{sec:app:PJ:operators} gives the complete argument as a lemma or a proposition, and the statement says which result of the main text it completes.
\Cref{sec:app:PJ:operators} also contains the exponent calculation for the family of forms of degree six in \cref{src:12.2:ex2}, which is \cref{app:PJ:sextic}, and examples of the same kind in which the set of all derivatives of the forms is large, which are \cref{app:PJ:large-derivatives}.

The two parts are independent of each other.
In each of them we keep the notation of the corresponding section of the main text.

\subsection{Counting on a domain given by bilinear conditions}\label{sec:app:PJ:domain}

The algorithm of \cref{src:13.5} learns the values of a table from its moments and splits the input cube where the learning fails.
Each moment is a sum of products of two half sums, by \eqref{eq:src:13.1}.
When the pairs are restricted to a domain $E$ given by bilinear conditions over $\F_2$, such a product is no longer the right quantity, because a pair outside $E$ must not be counted.
It is replaced by a weighted count of the pairs of $E$, and \cref{src:6.3} computes such counts in time below the number of pairs.
That theorem needs both lists to be long: the saving comes from buckets of $2^{\tau}$ entries, where $\tau$ is the logarithm of the shorter list divided by a multiple of $\log n$, and the theorem assumes that this logarithm is large compared with $\log^2 n$.
The recursion of \cref{src:13.5} shortens the two lists at every split.
We therefore stop the recursion once the rectangle has fewer than about $2n^{\delta}$ free bits, for a fixed $\delta<1$, and enumerate the remaining pairs directly.
Rectangles with more free bits keep a saving of order $1/\log n$ in the exponent, and we show that the stopped rectangles are few and cheap.

The setting is that of \cref{src:13.5} together with the conditions of \cref{sec:src:6.1}.

\begin{definition}\label{app:PJ:def1}
The input has $n$ bits.
We split it into a first half $a\in\{0,1\}^{n_A}$ and a second half $b\in\{0,1\}^{n_B}$ with $n_A=\ceil{n/2}$ and $n_B=\floor{n/2}$.
\begin{enumerate}[label=(\roman*)]
\item The table is
\[
  f(a,b)=\sum_{i=1}^{w}U_i(a)V_i(b)
\]
with integer factors of absolute value at most $2^{L}$, and the weights are separable, $w_A(a)w_B(b)$, with integer factors of absolute value at most $2^{H}$.
\item There are $h$ conditions $g_j(a,b)=u_j(a)^{T}v_j(b)$ over $\F_2$, with factors $u_j(a)$ and $v_j(b)$ as in \cref{sec:src:6.1}, of total width $v$.
The domain is the set $E$ of pairs $(a,b)$ with $g_j(a,b)=0$ for all $j$.
\item All factors $U_i(a)$, $u_j(a)$, $w_A(a)$ at one first half, and all factors $V_i(b)$, $v_j(b)$, $w_B(b)$ at one second half, are computed in time at most $T_0$.
\item The weighted nonzero count on $E$ is
\[
  N_E=\sum_{(a,b)\in E,\ f(a,b)\neq 0}w_A(a)w_B(b).
\]
\item For a set $\Lambda$ of integers, a pair $(a,b)\in E$ is exceptional if $f(a,b)\notin\Lambda$.
Pairs outside $E$ are never exceptional.
\end{enumerate}
\end{definition}

The letters $w$ and $v$ denote widths, and the weights always carry an index.
We use the notation $U(a)^{\alpha}$, $V(b)^{\alpha}$, $\abs{\alpha}$ and $\binom{j}{\alpha}$ of \cref{sec:src:13.3}, and $H_{2r}=\binom{w+2r}{2r}$ is the number of multi-indices $\alpha\in\N^{w}$ with $\abs{\alpha}\le 2r$.

The recursion works on rectangles.
Order the $n$ input bits alternately as $a_1,b_1,a_2,b_2,\dots$, and continue with the remaining bits of $a$ when $n$ is odd.
A prefix rectangle of depth $i$ is the set of pairs whose first $i$ bits in this order have prescribed values.
It is a product $A'\times B'$ of a subcube $A'$ of $\{0,1\}^{n_A}$ and a subcube $B'$ of $\{0,1\}^{n_B}$, and it has $m=n-i$ free bits.
A short check of the four cases of the parities of $n$ and $i$ shows that one of the two subcubes has $\ceil{m/2}$ free bits and the other has $\floor{m/2}$.
For instance, if $n$ is even and $i$ is odd, then $(i+1)/2$ bits of $a$ and $(i-1)/2$ bits of $b$ are fixed, so $A'$ has $(m-1)/2$ free bits and $B'$ has $(m+1)/2$.
Splitting a prefix rectangle on its next bit therefore splits the longer half, and the free lengths of the two halves never differ by more than one.
This is the rule for splitting of the proof of \cref{src:13.5}.

The first lemma computes a weighted count of the pairs of $E$ in a rectangle.
\Cref{src:6.3} counts the pairs of $E$ in all pairs of buckets of two lists, with arbitrary active subsets of the lists.
Integer weights are reduced to such counts by writing them in binary, as in Step~4 of the proof of \cref{src:6.2}.

\begin{lemma}\label{app:PJ:lem1}
Let $A'$ and $B'$ be lists of first halves and of second halves, of lengths $P$ and $Q$, and let $d$ be such that $P,Q\ge 2^{d}$ and that $d$ satisfies the hypothesis of \cref{src:6.3} with $v_*=v$ and $h_*=h$.
Let $\tau$ and $b_0=2^{\tau}$ be as in \cref{src:6.3}.
Let $x(a)$ and $y(b)$ be integer weights on the two lists with $\abs{x(a)},\abs{y(b)}<2^{\ell}$, already computed.
Then the weighted count
\[
  \sum_{a\in A',\ b\in B',\ (a,b)\in E}x(a)\,y(b)
\]
is computed deterministically in bit time
\[
  4\ell^{2}\,\frac{PQ}{b_0^{2}}\,\poly(n,v,h)+\poly(\ell)\,(P+Q).
\]
\end{lemma}

\begin{proof}
For an entry $a$ of $A'$ write $x(a)=\sigma(a)\sum_{s=0}^{\ell-1}x_s(a)2^{s}$ with a sign $\sigma(a)\in\{1,-1\}$ and binary digits $x_s(a)\in\{0,1\}$.
When $x(a)=0$ all digits vanish, and we take $\sigma(a)=1$.
In the same way write $y(b)=\rho(b)\sum_{t=0}^{\ell-1}y_t(b)2^{t}$ with a sign $\rho(b)$.
For $\sigma'\in\{1,-1\}$ and $0\le s<\ell$ let $A'_{\sigma',s}$ be the set of entries $a$ of $A'$ with $\sigma(a)=\sigma'$ and $x_s(a)=1$.
Define $B'_{\rho',t}$ in the same way.
For a pair $(a,b)$ we have
\[
  x(a)\,y(b)=\sigma(a)\rho(b)\sum_{s,t}x_s(a)\,y_t(b)\,2^{s+t},
\]
and $x_s(a)y_t(b)=1$ holds if and only if $a\in A'_{\sigma(a),s}$ and $b\in B'_{\rho(b),t}$.
Summing over the pairs of $E$ gives
\begin{equation}\label{eq:PJ:digits}
  \sum_{(a,b)\in E\cap(A'\times B')}x(a)\,y(b)
  =\sum_{\sigma',\rho'\in\{1,-1\}}\ \sum_{s,t=0}^{\ell-1}\sigma'\rho'\,2^{s+t}\,N\bigl(A'_{\sigma',s},B'_{\rho',t}\bigr),
\end{equation}
where $N(X,Y)$ denotes the number of pairs of $E$ with first entry in $X$ and second entry in $Y$.

Cut $A'$ and $B'$ once into static buckets of $b_0$ consecutive entries, as in \cref{src:6.3}.
For fixed $\sigma',s,\rho',t$ we call \cref{src:6.3} with the active subsets $A'_{\sigma',s}$ and $B'_{\rho',t}$.
It returns, for every pair of buckets, the number of pairs of $E$ with active entries in the two buckets, and $N(A'_{\sigma',s},B'_{\rho',t})$ is the sum of these $\ceil{P/b_0}\ceil{Q/b_0}$ counts.
One call, with the summation, takes $(PQ/b_0^{2})\poly(n,v,h)$ bit time, and there are $4\ell^{2}$ calls with the same static buckets.
The digits and the active subsets are read off the weights in time $\poly(\ell)(P+Q)$.
Every count is at most $PQ$, so the final combination \eqref{eq:PJ:digits} adds $4\ell^{2}$ integers of at most $\log_2(PQ)+2\ell+2$ bits.
\end{proof}

The second lemma computes the moments of the table restricted to $E$.
The identity \eqref{eq:src:13.1} holds pair by pair, so it survives the restriction, and every product of half sums becomes a weighted count of \cref{app:PJ:lem1}.

\begin{lemma}\label{app:PJ:lem2}
Let $R=A'\times B'$ be a prefix rectangle with $m$ free bits.
For $j\ge 0$ put
\[
  \mu_j^{w}(R)=\sum_{(a,b)\in E\cap R}w_A(a)w_B(b)\,f(a,b)^{j},
\]
and let $\mu_j(R)$ be the same sum with all weights equal to one, with $f(a,b)^0=1$.
\begin{enumerate}[label=(\roman*)]
\item For every $j\ge 0$,
\begin{equation}\label{eq:PJ:domain-moments}
  \mu_j^{w}(R)=\sum_{\abs{\alpha}=j}\binom{j}{\alpha}\sum_{(a,b)\in E\cap R}\bigl(w_A(a)U(a)^{\alpha}\bigr)\bigl(w_B(b)V(b)^{\alpha}\bigr),
\end{equation}
and the same identity holds for $\mu_j(R)$ with $w_A=w_B=1$.
\item Suppose that $d=\floor{m/2}$ satisfies the hypothesis of \cref{src:6.3} with $v_*=v$ and $h_*=h$, and put $\tau=\floor{d/(1024\log_2(n+v+h+2))}$.
Then the moments $\mu_j(R)$ for $0\le j\le 2r$ and $\mu_j^{w}(R)$ for $0\le j\le r-1$ are computed exactly in bit time
\[
  2H_{2r}\cdot 4(H+2rL+1)^{2}\cdot 2^{m-2\tau}\,\poly(n,v,h,w,r,L)+2^{\ceil{m/2}+1}\,\bigl(T_0+\poly(n,w,r,L,H)\bigr).
\]
\end{enumerate}
\end{lemma}

\begin{proof}
For (i), fix a pair $(a,b)$.
The multinomial theorem gives
\[
  f(a,b)^{j}=\Bigl(\sum_{i=1}^{w}U_i(a)V_i(b)\Bigr)^{j}=\sum_{\abs{\alpha}=j}\binom{j}{\alpha}\prod_{i=1}^{w}\bigl(U_i(a)V_i(b)\bigr)^{\alpha_i}=\sum_{\abs{\alpha}=j}\binom{j}{\alpha}U(a)^{\alpha}V(b)^{\alpha}.
\]
We multiply by $w_A(a)w_B(b)$ and sum over the pairs of $E\cap R$.
As in \eqref{eq:src:13.1}, the identity concerns entrywise powers of the table, and not the coefficients of a power of a polynomial.

For (ii), the inner sum in \eqref{eq:PJ:domain-moments} is the weighted count of \cref{app:PJ:lem1} with the weights $x(a)=w_A(a)U(a)^{\alpha}$ on $A'$ and $y(b)=w_B(b)V(b)^{\alpha}$ on $B'$.
For $\abs{\alpha}=j\le 2r$ these weights have absolute value at most $2^{H+jL}$, so $\ell=H+2rL+1$ bounds their bit lengths; for the unweighted moments the factor $2^{H}$ is absent.
The two lists have lengths $2^{\ceil{m/2}}$ and $2^{\floor{m/2}}$, so $P,Q\ge 2^{d}$ and $PQ=2^{m}$, and $b_0=2^{\tau}$.
The unweighted moments need one count for every $\alpha$ with $\abs{\alpha}\le 2r$, and the weighted moments one count for every $\alpha$ with $\abs{\alpha}\le r-1$.
These are at most $2H_{2r}$ counts, each of cost $4\ell^{2}2^{m-2\tau}\poly(n,v,h)$ by \cref{app:PJ:lem1}.
Before the counts we compute all factors on the two lists, in time $(2^{\ceil{m/2}}+2^{\floor{m/2}})T_0$.
For each $\alpha$ the weights $x(a)$ and $y(b)$ are products of at most $2r+1$ known integers of at most $\max(L,H)$ bits.
Over all $\alpha$ they cost $2H_{2r}\,2^{\ceil{m/2}+1}\poly(w,r,L,H)$, which is within the first term of the bound because $\ceil{m/2}+1\le m-2\tau$ for $m\ge 4$; the cases $m<4$ have constant size.
Finally, $\binom{j}{\alpha}\le j!$, every weighted count has absolute value at most $2^{m+2(H+2rL)}$, and the sum \eqref{eq:PJ:domain-moments} has at most $H_{2r}$ terms.
Hence all integers that occur have bit length polynomial in $m,r,L,H$ and $\log w$, and forming the sums is within the first term.
\end{proof}

Since $E\cap R$ is a finite set and $f$ takes integer values on it, the numbers $\mu_j(R)$ are the moments of the integer table $f$ restricted to $E\cap R$, with $\mu_0(R)=\abs{E\cap R}$.
\Cref{src:13.2} applies to this table whenever $E\cap R$ is not empty.
Its last assertion holds for arbitrary integer weights on the entries of the table: by its proof, the weighted zero mass is $\sum_x w(x)p_0(f(x))$, and the separability of the weights is used only to compute the weighted moments.
Here the weighted moments are the numbers $\mu_j^{w}(R)$ of \cref{app:PJ:lem2}.

The algorithm is the recursion of the proof of \cref{src:13.5}, with the moments of \cref{app:PJ:lem2} in place of \eqref{eq:src:13.1} and with one new rule for small rectangles.
Fix $0<\delta<1$ and an integer $c_0\ge 0$, and put
\[
  m_0=2\ceil{n^{\delta}}+c_0 .
\]
The procedure below is called on a prefix rectangle $R$ with $m$ free bits.
It is called first on the set of all pairs, which is the prefix rectangle of depth zero, and the recursion is carried out depth first.
\begin{enumerate}[label=(\arabic*)]
\item (Stopping rule.)
If $m<m_0$, enumerate the $2^{m}$ pairs $(a,b)$ of $R$.
For each pair compute the factors at $a$ and at $b$, test the $h$ conditions, compute $f(a,b)$, and add $w_A(a)w_B(b)$ if $(a,b)\in E$ and $f(a,b)\neq 0$.
Return the sum.
\item If $m\ge m_0$, compute the moments $\mu_0(R),\dots,\mu_{2r}(R)$ by \cref{app:PJ:lem2}.
If $\mu_0(R)=0$, the set $E\cap R$ is empty; return $0$.
\item Otherwise apply the test of \cref{src:13.2} to the table $f$ restricted to $E\cap R$.
If the table has at most $r$ distinct values, compute $\mu_0^{w}(R),\dots,\mu_{r-1}^{w}(R)$ by \cref{app:PJ:lem2}, compute the weighted zero mass $Z(R)$ of the table by \cref{src:13.2}, and return $\mu_0^{w}(R)-Z(R)$.
\item Otherwise split $R$ on its next bit into two prefix rectangles, call the procedure on both, and return the sum of the two answers.
\end{enumerate}
We call a rectangle with fewer than $m_0$ free bits small, and the other rectangles large.
A large rectangle on which the procedure reaches step~(4) is called failed.

The theorem below is the first extension of \cref{src:13.3:rem1} with its stopping rule.
Part~(ii) is the bound for the large rectangles that the remark refers to, together with the cost of the small rectangles.
Part~(iii) is the saving of order $n/\log n$ for $r\le c'_\epsilon n/\log^2 n$, under the promise on exceptions of \cref{src:13.5}.
In this subsection logarithms are to base two.

\begin{theorem}\label{app:PJ:stopping}
Let the input be as in \cref{app:PJ:def1}, let $r\ge 1$ and $q\ge 0$ be integers, and assume that some set $\Lambda$ of at most $r$ integers has at most $q$ exceptional pairs in $E$.
Neither $\Lambda$ nor the exceptional pairs are supplied.
Run the algorithm above with fixed $\delta\in(0,1)$ and $c_0\ge 0$.
\begin{enumerate}[label=(\roman*)]
\item The algorithm returns $N_E$ exactly, also when the assumption on $\Lambda$ fails.
\item Suppose that $w,v,h,L,H,T_0\le n^{C}$ for a fixed $C\ge 1$, and put
\[
  \kappa=\frac{1}{1024\log_2(n+v+h+2)},\qquad Q_*=\max\bigl(1,\min(2^{n},2q)\bigr).
\]
Then $\kappa\ge 1/(1024(C+2)\log_2 n)$ for $n\ge 2$.
For all $n$ larger than a bound that depends only on $\delta$ and $C$, the running time is at most
\begin{equation}\label{eq:PJ:total-time}
  (n+1)\,H_{2r}\,2^{\,n-\kappa(n-\log_2 Q_*)}\,\poly(n,r)+(2q+1)\,2^{m_0}\,\poly(n),
\end{equation}
where the degrees of the two polynomials depend only on $C$.
The space is at most the time.
\item For every fixed $\epsilon$ with $0<\epsilon\le 1$ there is $c'_\epsilon>0$, which depends also on $C$, such that the following holds.
If $q\le 2^{(1-\epsilon)n}$ and $r\le c'_\epsilon n/\log^2 n$, then the running time is $2^{\,n-\Omega_\epsilon(n/\log n)}$.
\end{enumerate}
\end{theorem}

The proof has three ingredients.
The count of visited rectangles is the one of the proof of \cref{src:13.3}: a failed rectangle contains an exceptional pair, so few rectangles fail at every depth.
A large rectangle has two halves with at least $\ceil{n^{\delta}}$ free bits each, so \cref{src:6.3} applies to it, and the counts save the factor $2^{2\tau}$, which is about $2^{\kappa m}$.
The small rectangles all lie at one depth, so they number at most $2q+1$, and each of them has fewer than $2^{m_0}=2^{O(n^{\delta})}$ pairs.

\begin{proof}
Step 1 (exactness).
The two rectangles produced by a split partition their parent, and the root is the set of all pairs.
A rectangle of depth $i$ has $n-i$ free bits, so every rectangle of depth larger than $n-m_0$ is small and is not split.
Hence the recursion terminates, and the rectangles on which it returns without splitting partition the set of all pairs.
We check that each of them returns the part of $N_E$ that comes from its pairs.
A small rectangle returns this part by enumeration.
A large rectangle with $\mu_0(R)=0$ contains no pair of $E$ and returns zero.
A large rectangle that passes the test of \cref{src:13.2} returns
\[
  \mu_0^{w}(R)-Z(R)=\sum_{(a,b)\in E\cap R}w_A(a)w_B(b)-\sum_{(a,b)\in E\cap R,\ f(a,b)=0}w_A(a)w_B(b),
\]
by the definition of the weighted zero mass and the remark after \cref{app:PJ:lem2}.
This is the part of $N_E$ from the pairs of $R$.
Summing over the partition gives $N_E$.
No property of $\Lambda$ was used.

Step 2 (number of rectangles).
Let $R$ be a failed rectangle.
Then $E\cap R$ is not empty and $f$ takes more than $r$ distinct values on it, by \cref{src:13.2}.
If $R$ contained no exceptional pair, every value of $f$ on $E\cap R$ would lie in $\Lambda$, and there would be at most $r$ of them.
So every failed rectangle contains an exceptional pair.
The rectangles of one depth are disjoint, so at most $\min(2^{i},q)$ rectangles of depth $i$ fail.
Every rectangle of depth $i\ge 1$ that the recursion visits is one of the two halves of a failed rectangle of depth $i-1$.
Hence at most $\min(2^{i},2q)$ rectangles of depth $i\ge 1$ are visited, and together with the root at most
\begin{equation}\label{eq:PJ:node-count}
  \min(2^{i},Q_*)
\end{equation}
rectangles of every depth $i$ with $0\le i\le n$.
This is the count of Step~3 of the proof of \cref{src:13.3}, with the exceptional pairs of $E$ in place of the exceptional assignments.

Step 3 (the bound on $\kappa$).
For $n\ge 2$ we have $n^{C}\ge n$ and
\[
  n^{C+2}-(n+2n^{C}+2)=n^{C}(n^{2}-2)-n-2\ge n(n^{2}-2)-n-2=(n-2)(n+1)^{2}\ge 0 .
\]
Since $v,h\le n^{C}$, this gives $\log_2(n+v+h+2)\le(C+2)\log_2 n$, which is the bound on $\kappa$.

Step 4 (large rectangles).
Let $R$ be a large rectangle with $m$ free bits, and put $d=\floor{m/2}$.
Since $m\ge m_0\ge 2\ceil{n^{\delta}}$, we have $d\ge\ceil{n^{\delta}}\ge n^{\delta}$.
By Step~3, $\log^2(n+v+h+2)\le(C+2)^{2}\log^2 n$, which is $o(n^{\delta})$.
Hence there is a bound $n_1$, depending only on $\delta$ and $C$, such that for $n\ge n_1$ the number $d$ satisfies the hypothesis $d\gg\log^2(n+v_*+h_*+2)$ of \cref{src:6.3} with $v_*=v$ and $h_*=h$, for every large rectangle.
We assume $n\ge n_1$ from now on.
\Cref{app:PJ:lem2} then computes the moments of $R$ with
\[
  \tau=\floor{\frac{d}{1024\log_2(n+v+h+2)}}=\floor{\kappa d}.
\]
Since $d\ge(m-1)/2$, we get $2\tau\ge 2\kappa d-2\ge\kappa(m-1)-2\ge\kappa m-3$, and therefore
\[
  2^{m-2\tau}\le 8\cdot 2^{(1-\kappa)m}.
\]
Also $\ceil{m/2}+1\le(1-\kappa)m+2$, because $\kappa\le 1/2$.
By \cref{app:PJ:lem2}, the moments of $R$ cost at most $H_{2r}2^{(1-\kappa)m}\poly(n,r)$, since $\ell=H+2rL+1$ and all other parameters are at most $n^{C}$.
The test of \cref{src:13.2} and the formula for the weighted zero mass cost a polynomial in $r$ and in the bit lengths of the moments.
These bit lengths are at most $m+2(H+2rL)+2r\log_2(w)+O(r\log r)$, because $\abs{f(a,b)}\le w2^{2L}$ and $\abs{E\cap R}\le 2^{m}$.
So the work at $R$, apart from the recursive calls, is at most
\begin{equation}\label{eq:PJ:node-cost}
  H_{2r}\,2^{(1-\kappa)m}\,\poly(n,r).
\end{equation}

Step 5 (small rectangles).
If $n<m_0$, the root is small, and the algorithm enumerates all $2^{n}<2^{m_0}$ pairs.
Otherwise the rectangle of depth $n-m_0$ has $m_0$ free bits and is large, and the rectangles of depth $n-m_0+1$ are small.
Small rectangles are not split, and the recursion visits a rectangle only if its parent failed, so every small rectangle that the algorithm visits has depth exactly $n-m_0+1$.
By \eqref{eq:PJ:node-count} there are at most $Q_*\le 2q+1$ of them.
Each has $2^{m_0-1}$ pairs.
For one pair the algorithm computes the factors at $a$ and $b$ in time $2T_0$, the $h$ conditions by inner products over $\F_2$ of total length $v$, and $f(a,b)$ by $w$ products of integers of at most $L$ bits.
So the small rectangles cost at most $(2q+1)2^{m_0}\poly(n)$ in all.

Step 6 (total time and space).
By \eqref{eq:PJ:node-count} and \eqref{eq:PJ:node-cost}, the large rectangles cost at most
\[
  H_{2r}\poly(n,r)\sum_{i=0}^{n}\min(2^{i},Q_*)\,2^{(1-\kappa)(n-i)} .
\]
We bound the sum as after \eqref{eq:S10:tail-sum}, with $\kappa$ in place of $\delta$.
Put $i_*=\log_2 Q_*$.
For $i\le i_*$ the term with index $i$ is at most $2^{i}2^{(1-\kappa)(n-i)}=2^{(1-\kappa)n+\kappa i}\le 2^{\,n-\kappa(n-i_*)}$.
For $i>i_*$ it is at most $Q_*2^{(1-\kappa)(n-i)}\le 2^{i_*}2^{(1-\kappa)(n-i_*)}=2^{\,n-\kappa(n-i_*)}$.
There are $n+1$ terms, which gives the first term of \eqref{eq:PJ:total-time}.
Step~5 gives the second term.
The sum counts every rectangle on which a test fails, and not only the rectangles at which the recursion stops.
The algorithm stores the tables of bucket counts of \cref{src:6.3} for one rectangle at a time, the factors on its two lists, and a recursion stack of depth at most $n$ with polynomially many numbers of polynomial length at each level.
The tables have the size of the time bound of \cref{src:6.3}, so the space is at most the time.
The space is not polynomial, unlike that of the algorithm of \cref{src:13.3}.

Step 7 (the saving).
Let $q\le 2^{(1-\epsilon)n}$, and put
\[
  c'_\epsilon=\frac{\epsilon}{8192\,(C+1)(C+2)} .
\]
Let $r\le c'_\epsilon n/\log^2 n$; in particular $2r\le n$ for $n\ge 2$.
If $q\ge 1$, then $Q_*\le 2q\le 2^{(1-\epsilon)n+1}$, and if $q=0$, then $Q_*=1$.
In both cases $n-\log_2 Q_*\ge\epsilon n-1$.
Next, $H_{2r}=\binom{w+2r}{2r}\le(w+2r)^{2r}$, and $w+2r\le n^{C}+n\le n^{C+1}$ for $n\ge 2$.
Hence
\[
  \log_2 H_{2r}\le 2r(C+1)\log_2 n\le\frac{2(C+1)c'_\epsilon n}{\log_2 n}=\frac{\epsilon n}{4096\,(C+2)\log_2 n}\le\frac{\kappa\epsilon n}{4},
\]
where the last step uses Step~3.
The first term of \eqref{eq:PJ:total-time} is therefore at most
\[
  2^{\,n-\kappa(\epsilon n-1)+\kappa\epsilon n/4}\poly(n)\le 2^{\,n-3\kappa\epsilon n/4}\poly(n)\le 2^{\,n-3\epsilon n/(4096(C+2)\log_2 n)}\poly(n).
\]
The second term is at most $3\cdot 2^{(1-\epsilon)n+2n^{\delta}+2+c_0}\poly(n)$.
Since $n^{\delta}$ and $\log n$ are $o(n/\log n)$, the sum of the two terms is at most $2^{\,n-\epsilon n/(2048(C+2)\log_2 n)}$ for all sufficiently large $n$.
This is $2^{\,n-\Omega_\epsilon(n/\log n)}$.
\end{proof}

\begin{remark}\label{app:PJ:rem1}
The stopping rule is needed only because \cref{src:6.3} requires the shorter list to have length $2^{d}$ with $d$ large compared with $\log^2(n+v+h+2)$.
Any $\delta\in(0,1)$ works, since the small rectangles cost $2^{O(n^{\delta})}$ each and there are at most $2q+1$ of them.
The constant $c'_\epsilon$ of the proof is one admissible choice.
The bound on the number of values enters only through the factor $H_{2r}$, which must stay below the saving $2^{\kappa\epsilon n}$ of the large rectangles.
Without the domain, \cref{src:13.5} saves a fraction of order $\epsilon$ of the exponent; here the fraction is of order $\epsilon/\log n$, because the counts of \cref{src:6.3} save only the bucket size.
In exchange the domain $E$ may be cut out by arbitrary bilinear conditions of polynomial width over $\F_2$, which correlate the two halves, and the exceptional pairs and the signed separable weights are as in \cref{src:13.5}.
\end{remark}

\subsection{Reachable coefficient operators, profiles and repairs}\label{sec:app:PJ:operators}

This subsection completes the proofs of \cref{sec:src:12}, taking the results of that section in order.
The proofs of \cref{src:12.3:lem1} and \cref{src:12.7}, the identity of \cref{src:12.4:rem1} and the two counting bounds of \cref{src:12.2:ex2} are complete in the main text, and we add nothing to them.
For the results in the first column of \cref{tab:PJ:status}, the main text gives the argument but leaves out a computation, a case or an explicit bound.
The second column says what is added, and the third where it is.
We keep the notation of \cref{sec:src:12}.
In particular $\omega_0=\log_2 7$, $L=1+\ceil{\log_2 M}$ over $\Z/M\Z$, and the letters $d$, $t$, $h$, $v$, $S$ have the meaning of \cref{src:12.2:def1} in the parts on composed inputs.

\begin{table}[ht]
\centering
\small
\begin{tabularx}{\linewidth}{@{}>{\raggedright\arraybackslash}p{0.27\linewidth}>{\raggedright\arraybackslash}X>{\raggedright\arraybackslash}p{0.2\linewidth}@{}}
\toprule
Result & What is added & Where \\
\midrule
\Cref{src:12.1} & cost of the descent over $\Z/M\Z$, for both shapes of the matrix & \cref{app:PJ:lem3} \\
\Cref{src:12.2} & bit lengths in the integer shear pass & \cref{app:PJ:lem4} \\
\Cref{src:12.2}, (iv) and cost & native degree and size of the quotient circuit & \cref{app:PJ:lem5} \\
\Cref{src:12.2}, (iii) & the version with sparse dictionaries & \cref{app:PJ:lem6} \\
\Cref{src:12.2:ex2} & bound by the largest arena; the family of sextics; large sets of derivatives & \cref{app:PJ:cor1,app:PJ:sextic,app:PJ:large-derivatives} \\
\Cref{src:12.3} & parameters, sizes of primes, numbers of oracle calls and gates & \cref{app:PJ:lem7} \\
bucket energies (text before \cref{src:12.3:rem1}) & computation over the cyclic algebra, with bit lengths & \cref{app:PJ:lem8} \\
\Cref{src:12.3:rem1} & elimination along an order, with bit lengths & \cref{app:PJ:lem9} \\
\Cref{src:12.4} & parameters, the median, the size of the output & \cref{app:PJ:lem10} \\
\Cref{src:12.3:rem2} & observations of the support only & \cref{app:PJ:lem11} \\
\Cref{src:12.5} & the constants of the colouring and of $\beta_4$ & \cref{app:PJ:lem12} \\
\Cref{src:12.6} & explicit bit bounds and the cost of the verifier & \cref{app:PJ:lem13} \\
\Cref{src:12.4:ex1} & an explicit constant for the bound $\Omega(n^{2})$ & \cref{app:PJ:lem14} \\
\bottomrule
\end{tabularx}
\caption{Results of \cref{sec:src:12} whose proofs are completed in this subsection.}
\label{tab:PJ:status}
\end{table}

\subsubsection{Generating rows}

The proof of \cref{src:12.1} in the main text treats both shapes of the matrix over a field.
Over $\Z/M\Z$ it bounds the number of calls of the descent and then refers to the field case for the cost.
The descent also computes residuals, combines coordinate matrices of different calls and recombines by the Chinese remainder theorem.
The next lemma charges these steps.

\begin{lemma}\label{app:PJ:lem3}
In the proof of \cref{src:12.1}, let $s=\min(a,b)$ and $N=\max(a,b)$.
\begin{enumerate}[label=(\roman*)]
\item Over a field the recursion on the columns uses $O\bigl(Ns^{\omega_0-1}(2+\log_2(N/s))\bigr)$ field operations.
\item Over $\Z/M\Z$ one pass, whether it runs to the end or stops with a factorization, uses $O\bigl(Ns^{\omega_0-1}(2+\log_2(N/s))\bigr)$ operations modulo $M$ and at most $ab$ computations of a number $g_z$ or of an inverse.
\item Over $\Z/M\Z$ the whole descent makes fewer than $2\log_2 M$ calls, and the residuals, the combined coordinate matrices, the divisions by $g$ and the Chinese remainder steps of one call cost $O(LNs^{\omega_0-1})$ operations modulo $M$.
\end{enumerate}
Every operation modulo $M$, every $g_z$, every inverse and every pair of B\'ezout coefficients costs $\poly(L)$ bit operations.
Hence the descent costs $O\bigl(Ns^{\omega_0-1}\poly(L,\log(a+b+2))\bigr)$, which is the bound of \cref{src:12.1}, and this includes the output of the coordinates.
\end{lemma}

\begin{proof}
For (i), suppose first $a\ge b$, so that $s=b$.
At depth $k$ of the recursion on the columns there are $2^{k}$ subproblems with $a$ rows and $b/2^{k}$ columns, up to rounding.
In a subproblem of width $w'$ the selected sets have at most $w'$ elements.
Its two products $C\,A_R[I,{:}]$ and $E\,C[J,{:}]$ have one dimension $a$ and the other dimensions at most $w'$, so they split into $O(a/w')$ products of square blocks of side $w'$, and cost $O(a\,w'^{\,\omega_0-1})$.
Level $k$ therefore costs $O(ab^{\omega_0-1}2^{k(2-\omega_0)})$, and the sum over $k$ is $O(ab^{\omega_0-1})$ because $2^{2-\omega_0}<1$.
Suppose now $a<b$, so that $s=a$.
At a level whose subproblems have width $w'\ge a$, the selected sets have at most $a$ elements, a product splits into $O(w'/a)$ products of square blocks of side $a$, and the level costs $O((b/w')\cdot(w'/a)\cdot a^{\omega_0})=O(ba^{\omega_0-1})$.
There are at most $1+\log_2(b/a)$ such levels.
The subproblems below them have width at most $a$, and they are at most $2b/a$ in number; by the first case each of them, with its own recursion, costs $O(a\cdot a^{\omega_0-1})$, so together $O(ba^{\omega_0-1})$.

For (ii), a pass is the same recursion, with operations modulo $M$ and with pivots that are units.
Its products have the same shapes as over a field, so the count of (i) applies.
At a column of a base case the pass computes $g_z=\gcd(M,z^{L}\bmod M)$ for each of at most $a$ nonzero entries, and the inverse of the pivot if it selects one.
There are $b$ columns at the base, which gives at most $ab$ such computations.
A pass that stops with a factorization does at most this work.

For (iii), the bound on the number of calls is the potential argument of the main text: fewer than $\log_2 M$ factorizations and at most $\log_2 M$ passes that run to the end.
Every call works with a matrix of the same shape $a\times b$, because $B/g$ and the reductions of $A$ modulo the factors of $M$ have this shape.
One call does the following, besides its pass.
\begin{itemize}
\item The residual $B=A-C\,A[I,{:}]$.
A pass selects at most one row for each column and at most $a$ rows, so $\abs{I}\le s$.
The product of the $a\times\abs{I}$ matrix $C$ and the $\abs{I}\times b$ matrix $A[I,{:}]$ splits into $O(N/s)$ products of square blocks of side $s$, at cost $O(Ns^{\omega_0-1})$.
\item The division of $B$ by $g$, and the computation of $g$ as a gcd of $M$ and the entries of $B$: $O(ab)$ operations, and $ab=Ns\le Ns^{\omega_0-1}$.
\item The combined coordinates $[\,C-E\,C[J,{:}],\ E\,]$.
Here $\abs{I}\le s$ and $\abs{J}\le\min(a,b\log_2 M)\le\min(a,bL)$.
If $a\ge b$, the product $E\,C[J,{:}]$ of an $a\times\abs{J}$ and a $\abs{J}\times\abs{I}$ matrix splits into $O((a/b)L)$ products of square blocks of side $b$, at cost $O(Lab^{\omega_0-1})$.
If $a<b$, all three dimensions are at most $a$, and the cost is $O(a^{\omega_0})\le O(ba^{\omega_0-1})$.
\item After a factorization $M=M_1M_2$, the two coordinate matrices are extended by zero columns to $I_1\cup I_2$, which has at most $\min(a,bL)$ elements, and combined entry by entry as $C=e_1C_1+e_2C_2$ modulo $M$, where $e_1\equiv 1$, $e_2\equiv 0$ modulo $M_1$ and $e_1\equiv 0$, $e_2\equiv 1$ modulo $M_2$ come from one B\'ezout relation between $M_1$ and $M_2$.
This costs $O(a\min(a,bL))\le O(LNs)$ operations.
\end{itemize}
Each item is $O(LNs^{\omega_0-1})$, since $s\le s^{\omega_0-1}$.
The numbers modulo $M$ have at most $L$ bits, so every operation, gcd, inverse and B\'ezout relation costs $\poly(L)$ bit operations.
Summing (ii) and (iii) over fewer than $2\log_2 M\le 2L$ calls, and using $2+\log_2(N/s)\le 2+\log_2(a+b)$, gives the stated bound.
\end{proof}

\subsubsection{Circuits applied to forms of small degree}

The proof of \cref{src:12.2} in the main text is complete for the zero test, for the witness and for the identities that give the exact quotient.
Three parts of its accounting are brief there.
The first is the claim that the integers in the shear pass stay short.
The second is the size of the quotient circuit and the degree that item~(iv) of the theorem refers to.
The third is the version with sparse dictionaries of item~(iii).
The next three lemmas state and prove them in detail.
We use the notation of \cref{src:12.2} and of its proof.

The first lemma bounds the integers that occur when a column with entries in $[0,M-1]$ goes through the formal Hasse shift with integer coefficients.
The idea is that every intermediate vector is the image of the column under a simultaneous substitution with a subset of the arrows, so that each monomial of the column expands into a product of at most $d$ short sums.

\begin{lemma}\label{app:PJ:lem4}
In the integral computation of the proof of \cref{src:12.2}, let $w$ be a column of the arena at cut $i-1$ with entries in $[0,M-1]$ and with at most $W'$ nonzero entries.
Apply to $w$ the elementary shears of the formal Hasse shift at $x_i$, with their integer coefficients $r_{i,b,z',z}\in[0,M-1]$, in the order of the proof of \cref{src:12.2}, expanding every power of a target by the binomial formula, and then delete the monomials of the finished tags.
Then every integer that occurs in this computation, the final coefficients of $y^{0},\dots,y^{d}$ included, has absolute value at most
\[
  (W'+1)\,M\,\bigl[(1+E_i)\,M\,(d+1)\bigr]^{d},
\]
and so has bit length $O\bigl(\log(W'+1)+(d+1)(L+\log(2+E_i+d))\bigr)$.
\end{lemma}

\begin{proof}
For a set $T$ of arrows of the shift at $x_i$, let $\sigma_T$ be the simultaneous substitution that sends every symbol $z$ to $z$ plus the terms $r_{i,b,z',z}y^{b}z'$ of the arrows in $T$ with target $z$, the scalar terms included.

We claim that after any initial segment of the sequence of elementary shears the current vector is $\sigma_T(w)$, where $T$ is the set of arrows applied so far.
The proof is the argument of the proof of \cref{src:12.2}, applied to $T$.
Follow one symbol $z$.
The shears applied before the first one with target $z$ have targets of smaller grade, or of the same grade but different from $z$, and they fix $z$.
The shears in $T$ with target $z$ add their terms to $z$.
The symbols they add have grade smaller than that of $z$, and every shear of the segment with such a target was applied before the first shear with target $z$.
Every later shear of the segment has a target different from $z$ whose grade is at least that of $z$, so it fixes $z$ and the added symbols.
Thus the composition and $\sigma_T$ agree on every symbol, and both are ring homomorphisms.

Now let $s=z_1\cdots z_k$ be a basis monomial of the arena.
Every symbol has cost at least one and $s$ has cost at most $d$, so $k\le d$.
For every set $T$,
\[
  \sigma_T(s)=\prod_{l=1}^{k}\Bigl(z_l+\sum_{\text{arrows of }T\text{ with target }z_l}r_{i,b,z',z_l}\,y^{b}z'\Bigr).
\]
Each factor is a sum of at most $1+E_i$ terms whose coefficients have absolute value at most $M$.
Expanding the product, the sum of the absolute values of all terms of the expansion of $\sigma_T(s)$ is at most $((1+E_i)M)^{k}\le((1+E_i)M)^{d}$.
The binomial formula for a power $z^{e}$ of a target produces the terms of this expansion with their integer multiplicities, so every partial sum formed while a shear is applied is also bounded by this number.

While the shears are applied, every entry of the current vector is a sum of terms of the expansions of $\sigma_T(s)$ or $\sigma_{T'}(s)$, for the monomials $s$ of $w$ and two sets $T\subseteq T'$ of arrows, multiplied by the entries of $w$.
So every integer that occurs has absolute value at most $W'M((1+E_i)M)^{d}$, which is at most the bound of the lemma.
The deletion of monomials removes entries and creates no new integer.
The bound on the bit length follows by taking logarithms, with $\log_2 M<L$.
\end{proof}

The second lemma concerns the quotient circuit.
Item (iv) of \cref{src:12.2} says that the bound on the degree in the native variables can be kept by separating the grades.
The bound is the checked degree $d$: every gate of the quotient circuit gets formal degree at most $d$ in $x_1,\dots,x_t$.
Without the separation a prefix polynomial $\alpha_i$ could multiply a power $x_i^{a}$ with a column of the wrong grade, and its formal degree could exceed $d$.
The lemma also counts the gates of the circuit and shows that they are within \eqref{eq:src:12.1}.
In the main text this count is summarized in one sentence.

\begin{lemma}\label{app:PJ:lem5}
In the modular case of the proof of \cref{src:12.2}, run the procedure once for each initial grade $D\in\{0,\dots,d\}$: the initial state is replaced by its part $v_D$ whose monomials have total grade $D$, and at every cut the columns of $B_i$ are selected separately among the candidates of each remaining grade.
\begin{enumerate}[label=(\roman*)]
\item $F$ vanishes modulo $M$ if and only if every run accepts, and in every run $b_i\le W_iL$ at every cut.
\item In the run for $D$, every column of $B_i$ consists of monomials of one total grade $g$, and the entry of $\alpha_i$ that belongs to this column is computed with formal degree $D-g$ in $x_1,\dots,x_i$.
Every summand of the quotient formula of this run is computed with formal degree $D$ in the native variables.
The circuit for $F/M$, the sum of the quotients of the runs, therefore has formal degree at most $d$.
\item Besides the suffix polynomials of single generators, the quotient circuit of one run has
\[
  O\bigl(d^{2}\,W_i^{\circ}(b_{i-1}+1)+d\,n_i(b_i+1)\bigr)
\]
gates at step $i$, and $O(dW_0)$ gates for $\Phi_0(v_{\mathrm{def}})$ and the readout.
This is within $\poly(d,L)$ times \eqref{eq:src:12.1}.
The suffix polynomials of single generators at all steps cost a polynomial in $S$, $t$, $h$, $\binom{t+h}{h}$ and $L$, which belongs to the preparation of the theorem.
\end{enumerate}
\end{lemma}

\begin{proof}
Every symbol has grade at most its cost, so the total grade of a monomial of an arena is at most $d$.
The map $\Phi_0$ sends a monomial of total grade $D$ to a product of forms whose degrees add up to $D$, so $\Phi_0(v_D)$ is the homogeneous component $F_D$ of $F$ of degree $D$.
Components of different degrees have disjoint monomials over every coefficient ring.
So $F$ vanishes modulo $M$ if and only if every $F_D$ does, and the run for $D$ tests $F_D$.

An elementary shear replaces a symbol of grade $a_z$ by a symbol of grade $a_z-b$ times $y^{b}$, or by the scalar $y^{a_z}$, so it keeps the sum of the total grade and the degree in $y$.
The deletion removes monomials.
Hence $U_{i,a}$ maps a column of total grade $g$ to a column of total grade $g-a$, and the candidates $U_{i,a}B_{i-1}$ have one grade each, by induction from the single column $v_D$ of grade $D$.
We select among the candidates of each grade $g'$ separately.
These candidates are vectors on the monomials of total grade $g'$ of the arena at cut $i$, so by \cref{src:12.1} we select at most $L$ times as many of them as there are such monomials, and at most this number over a field.
Adding over $g'$ gives $b_i\le W_iL$.
This proves (i).
The coordinates $R_{i,a}[c',c]$ returned by the selection vanish unless the grade of the column $c'$ of $B_i$ equals the grade of the column $c$ of $B_{i-1}$ minus $a$.

For (ii), the circuit computes the suffix polynomial $\Phi_i(z)$ of a generator from the coefficient table of $g_z$, by summing its monomials that contain none of $x_1,\dots,x_i$, so its formal degree is the grade $a_z$.
The defect $e_{i,b,z}$ is a form of degree $a_z-b$ given by its table, so $E_{i,z}=\sum_{b\ge1}x_i^{b}e_{i,b,z}(0,\dots,0,x_{i+1},\dots,x_t)$ has formal degree $a_z$.
The polynomial $\Phi_i(U_i(x_i)z)=\Phi_i(z)+\sum r_{i,b,z',z}x_i^{b}\Phi_i(z')$, with the scalar term, has formal degree $a_z$, since $z'$ has grade $a_z-b$.
For a monomial $s$, the circuits for $\Phi_i(s)$ and for the telescoped sum $E_{i,s}$ of the proof of \cref{src:12.2} are sums of products of these polynomials, one factor for each symbol of $s$, and so have formal degree equal to the total grade of $s$.
Now $\alpha_0=1$ belongs to the column $v_D$ of grade $D$, and
\[
  \alpha_i[c']=\sum_{a}x_i^{a}\sum_{c}R_{i,a}[c',c]\,\alpha_{i-1}[c],
\]
where only columns $c$ of grade $g'+a$ occur when $c'$ has grade $g'$.
By induction $\alpha_{i-1}[c]$ has formal degree $D-g'-a$, so $\alpha_i[c']$ has formal degree $D-g'$.
The carry matrix $C_{i,a}=(U_{i,a}B_{i-1}-B_iR_{i,a})/M$ maps a column $c$ of grade $g$ to monomials of grade $g-a$, because both terms do.
So the summand $\Phi_i(C_i(x_i)\alpha_{i-1})$ is a sum of products $x_i^{a}\cdot\Phi_i(s)\cdot\alpha_{i-1}[c]$ of formal degrees $a$, $g-a$ and $D-g$.
The summand $E_i^{\mathrm{suf}}(B_{i-1}\alpha_{i-1})$ is a sum of products $E_{i,s}\cdot\alpha_{i-1}[c]$ with $s$ of grade $g$, of formal degrees $g$ and $D-g$.
The readout $(\lambda B_t/M)\alpha_t$ involves only columns of grade zero, whose entries of $\alpha_t$ have formal degree $D$, and $\Phi_0(v_{\mathrm{def}})$ involves only monomials of grade $D$.
This proves (ii).

For (iii), fix a step $i$ and suppose that the generator polynomials $\Phi_{i-1}(z)$, $\Phi_i(z)$, $\Phi_i(U_i(x_i)z)$ and $E_{i,z}$ are built.
The polynomials $\Phi_i(U_i(x_i)z)$ for all generators $z$ cost $O(d(1+E_i))$ gates, one product and one sum for each arrow and each power of $x_i$.
For a monomial $s=z_1\cdots z_k$ with $k\le d$ that occurs in a column of $B_{i-1}$, the sum
\[
  E_{i,s}=\sum_{j=1}^{k}\Bigl(\prod_{j'<j}\Phi_{i-1}(z_{j'})\Bigr)E_{i,z_j}\Bigl(\prod_{j'>j}\Phi_i(U_i(x_i)z_{j'})\Bigr)
\]
costs $O(d^{2})$ gates.
For a monomial $s$ that occurs in a column of $C_{i,a}$, the product $\Phi_i(s)$ costs $O(d)$ gates.
There are at most $W_{i-1}\le W_i^{\circ}$ monomials of the first kind and at most $W_i\le W_i^{\circ}$ of the second kind.
The vector $\alpha_i=R_i(x_i)\alpha_{i-1}$ costs $O(n_ib_i+d)$ gates, because $R_{i,a}$ has $b_ib_{i-1}$ entries for each of the $d+1$ values of $a$ and $n_i=(d+1)b_{i-1}$.
The vector $C_i(x_i)\alpha_{i-1}$ costs $O(W_in_i+d)$ gates, and its pairing with the polynomials $\Phi_i(s)$ costs $O(W_i)$ more.
The pairing $E_i^{\mathrm{suf}}(B_{i-1}\alpha_{i-1})$ costs $O(W_{i-1}b_{i-1})$ gates.
Since $W_in_i=(d+1)W_ib_{i-1}\le(d+1)W_i^{\circ}b_{i-1}$, this gives the bound of (iii) for step $i$.
The vector $v_{\mathrm{def}}$ has at most $W_0$ entries, each multiplied by a product $\Phi_0(s)$ of $O(d)$ gates, and the readout has $b_t$ gates.

If $b_{i-1}=0$, the reachable module is zero and no later step is carried out, so we may assume $b_{i-1}\ge 1$, and then $W_i^{\circ}(b_{i-1}+1)\le 2(1+E_i)W_i^{\circ}b_{i-1}$.
The columns of $B_i$ are selected among the $n_i$ candidates, so $b_i\le\min(n_i,W_iL)$, and therefore
\[
  n_i(b_i+1)\le 2L\max(W_i,n_i)\min(W_i,n_i)+n_i\le 3L\max(W_i,n_i)\min(W_i,n_i)^{\omega_0-1},
\]
using $\min(W_i,n_i)\ge 1$ and $\omega_0\ge 2$.
Both terms are thus within $\poly(d,L)$ times the bracket of \eqref{eq:src:12.1}, and $dW_0$ is at most $d$ times its first term $SW_0^{2}$.

Finally, a generator of tag $\ell$ is a form of degree at most $h$, with a table of at most $\binom{t+h}{h}$ coefficients that are scalar circuits.
The polynomials $\Phi_i(z)$ and $E_{i,z}$ for one generator and one step cost $O(d\binom{t+h}{h})$ gates and the scalar carries of its defect table.
There are at most $v\,h\binom{t+h}{h}L$ generators, by \cref{src:12.1}, and $t$ steps, so this part is a polynomial in $S$, $t$, $h$, $\binom{t+h}{h}$ and $L$.
The $d+1$ runs multiply all bounds by $d+1$, which is absorbed in the polynomial factors.
\end{proof}

The third lemma is the version of the algorithm that never enumerates an arena.
It replaces the dimension of an arena by the number of monomials that the computation stores.
In the initial expansion this version reduces every coefficient to its residue at once and keeps the carries as an ordinary circuit; this adds one summand to the quotient formula.

\begin{lemma}\label{app:PJ:lem6}
Run the integral computation of the proof of \cref{src:12.2} with sparse dictionaries, keyed by the sorted lists of exponents of the monomials, as follows.
\begin{enumerate}[label=(\alph*)]
\item For every gate $g$ of $P$ keep a sparse vector $A_g$ of monomials in the top symbols, with coefficients in $[0,M-1]$, and an ordinary circuit $E_g$ in the native variables, such that the polynomial $F_g$ that the gate $g$ computes on the forms satisfies
\begin{equation}\label{eq:PJ:gate-invariant}
  F_g=\Phi_0(A_g)+M\,E_g .
\end{equation}
Put $v=A_{\mathrm{out}}$ and $E_{\mathrm{in}}=E_{\mathrm{out}}$ for the output gate.
\item At step $i$, apply the integer shears to the stored entries of the columns of $B_{i-1}$ without any reduction modulo $M$, and select and form the carries on the monomials that occur in the candidates.
\end{enumerate}
Let $s_g$ be the number of monomials of $A_g$, let $K_i$ be the number of distinct monomials that occur at step $i$ in any column and at any stage of the shear pass, before and after cancellations modulo $M$, and let $K'_i$ be the number of distinct monomials of the candidates $U_{i,a}B_{i-1}$.
Then the following hold.
\begin{enumerate}[label=(\roman*)]
\item $F$ vanishes modulo $M$ if and only if the test on $v$ accepts, and on acceptance
\[
  F/M=E_{\mathrm{in}}+(\lambda B_t/M)\,\alpha_t+\sum_i\Bigl\{\Phi_i\bigl(C_i(x_i)\,\alpha_{i-1}\bigr)+E_i^{\mathrm{suf}}(B_{i-1}\alpha_{i-1})\Bigr\}.
\]
\item The initial expansion and the circuits $E_g$ cost $\poly(d,h,L,\log(S+t+2))$ times
\[
  S+\sum_{g=uv}(1+s_u)(1+s_v)+\sum_{g=u\pm v}(s_u+s_v),
\]
where the sums run over the products and over the sums and differences of $P$.
\item The shear pass at step $i$ costs $O\bigl((1+E_i)(1+K_i)\,b_{i-1}\poly(d,h,L,\log(S+t+K_i))\bigr)$.
The selection, the carry matrices and the remaining gates of the quotient circuit cost the second term of the bracket of \eqref{eq:src:12.1} and the bound of \cref{app:PJ:lem5}(iii), with $K'_i$ in place of $W_i$ and $K_i$ in place of $W_i^{\circ}$.
\Cref{app:PJ:lem4} holds with $W'$ the number of stored entries of the column.
\end{enumerate}
A monomial that is not stored has coefficient zero in the expansion that was computed; no sparsity of the input is assumed.
\end{lemma}

\begin{proof}
For (a) we construct $A_g$ and $E_g$ gate by gate.
At an input $Y_\ell$ put $A_g=z_\ell$, the top symbol of tag $\ell$, and $E_g=0$; then $F_g=g_\ell=\Phi_0(z_\ell)$.
At a constant gate with integer value $c$, given by a scalar circuit, let $A_g$ be the residue of $c$ in $[0,M-1]$ times the empty monomial, and let $E_g$ be the scalar circuit for $(c-A_g)/M$ that the scalar carries of Step~1 of the proof of \cref{src:7.3} construct without evaluating $c$.
At a sum $g=u+v$ form $A_u+A_v$ by merging the two dictionaries, and write it as $A_g+MC_g$ with $A_g$ in $[0,M-1]$ and with a carry vector $C_g$ of entries $0$ and $1$.
Put $E_g=E_u+E_v+\Phi_0(C_g)$.
Then
\[
  F_g=F_u+F_v=\Phi_0(A_u+A_v)+M(E_u+E_v)=\Phi_0(A_g)+M\bigl(\Phi_0(C_g)+E_u+E_v\bigr).
\]
A difference is the same, with carries $0$ and $-1$.
At a product $g=uv$ form the integer product $A_uA_v$ by going through the pairs of stored monomials, and write it as $A_g+MC_g$ with $A_g$ in $[0,M-1]$ and an integer carry vector $C_g$.
For any polynomials $X,Y,Z,T$ we have $(X+MY)(Z+MT)-XZ=M\bigl(Y(Z+MT)+XT\bigr)$.
With $X=\Phi_0(A_u)$, $Y=E_u$, $Z=\Phi_0(A_v)$, $T=E_v$ this gives
\[
  F_g=F_uF_v=\Phi_0(A_uA_v)+M\bigl(E_uF_v+\Phi_0(A_u)E_v\bigr)=\Phi_0(A_g)+M\bigl(\Phi_0(C_g)+E_uF_v+\Phi_0(A_u)E_v\bigr),
\]
and we put $E_g=\Phi_0(C_g)+E_uF_v+\Phi_0(A_u)E_v$.
Here $F_v$ is the gate $v$ of $P$ applied to the forms, an ordinary circuit that we have.
By induction \eqref{eq:PJ:gate-invariant} holds at every gate.
The monomials of $A_g$ have weighted degree and occurrences of tags bounded as in the proof of \cref{src:12.2}, so they are basis monomials of the arena at cut $0$.
Every step is division-free, and $E_g$ is an ordinary circuit.

For (i), at the output $F=\Phi_0(v)+ME_{\mathrm{in}}$, so $F$ and $\Phi_0(v)$ agree modulo $M$, and the test of the proof of \cref{src:12.2} on $v$ decides whether $F$ vanishes modulo $M$.
On acceptance the proof of \cref{src:12.2} gives a circuit for $\Phi_0(v)/M$.
Since the entries of $v$ lie in $[0,M-1]$, we have $v=B_0\alpha_0$ and $v_{\mathrm{def}}=0$, and adding $E_{\mathrm{in}}$ gives the formula.

For (ii), a product gate goes through $s_us_v$ pairs of monomials, multiplies coefficients smaller than $M$, adds into the dictionary, and reduces the at most $s_us_v$ results with their carries.
The circuit $\Phi_0(C_g)$ uses $O(d)$ gates for each of these monomials, a product of at most $d$ forms $g_z$, which are inputs of the circuit; the circuit $\Phi_0(A_u)$ uses $O(ds_u)$ gates; and $E_g$ needs $O(1)$ gates more.
A sum or difference merges $s_u+s_v$ entries.
A dictionary operation compares sorted exponent lists of length at most $d$, whose labels name generators and have $O(h\log(t+h)+\log(SL))$ bits, and a balanced search tree needs $O(\log(2+s_u s_v))$ comparisons.
The arithmetic is on numbers of $O(L)$ bits, apart from the constants of $P$, whose carries are scalar circuits.

For (iii), a column is a dictionary with at most $K_i$ entries at any time.
An elementary shear scans the stored monomials that contain its target, and replaces each of them by at most $d+1$ monomials by the binomial formula.
So one shear costs $O((1+K_i)\poly(d,\log K_i))$ dictionary operations, and the $E_i$ shears and the deletion of the monomials of finished tags cost $O((1+E_i)(1+K_i))$ such operations per column.
The integers have the bit length of \cref{app:PJ:lem4}, whose proof uses only the number of stored entries of the column.
No entry is reduced modulo $M$ during the pass.
So a monomial whose coefficient is divisible by $M$ but not zero stays stored and enters the carries, as the exact quotient requires.
For the selection, index the rows of the candidate matrix by the $K'_i$ monomials that occur in the candidates; the other monomials of the arena carry only zeros.
\Cref{src:12.1} on the transposed $n_i\times K'_i$ matrix costs $\max(K'_i,n_i)\min(K'_i,n_i)^{\omega_0-1}\poly(L,\log(K'_i+n_i+2))$ and gives $b_i\le\min(n_i,K'_iL)$.
The carries $C_{i,a}$ are computed on the same $K'_i$ rows, and the circuits $E_{i,s}$ and $\Phi_i(s)$ are built only for the monomials $s$ that are stored in the columns of $B_{i-1}$ and of the carries.
The count of \cref{app:PJ:lem5}(iii) then goes through with these numbers.
A monomial that is not stored has received no term in the expansion, so its coefficient is zero, and it is omitted for this reason and not by an assumption of sparsity.
\end{proof}

In particular the version of \cref{src:12.2}(iii) costs $\poly(d,h,L,\log(KS+t+2))$ times
\[
  S+\sum_{g=uv}(1+s_u)(1+s_v)+\sum_{g=u\pm v}(s_u+s_v)+\sum_i\Bigl[(1+E_i)(1+K_i)\,b_{i-1}+\max(K'_i,n_i)\min(K'_i,n_i)^{\omega_0-1}\Bigr],
\]
with $K=\max(1,\max_i K_i)$, in addition to the preparation.
Since every stored monomial belongs to the corresponding arena, $K_i\le W_i^{\circ}$, $K'_i\le W_i$ and $s_g\le W_0$, so this is never worse than \eqref{eq:src:12.1}, up to the polynomial factors.

The following bound in terms of the largest arena is the form in which the cost of \cref{src:12.2} enters the examples below.
It replaces every measured number by its worst case.

\begin{corollary}\label{app:PJ:cor1}
In the setting of \cref{src:12.2}, let $W_*$ be as there and $E_*=\max_iE_i$.
The zero test and the construction of the circuit for $F/M$ cost at most
\[
  \poly\Bigl(S,t,h,\binom{t+h}{h},L\Bigr)+\poly\bigl(d,h,L,\log(W_*S+t+2)\bigr)\Bigl[SW_0^{2}+t\,(1+E_*)\,W_*^{2}+t\,W_*^{\omega_0}\Bigr].
\]
\end{corollary}

\begin{proof}
The intermediate arena at step $i$ contains the arenas at the cuts $i-1$ and $i$, so $W_{i-1},W_i\le W_i^{\circ}\le W_*$, and $W_0\le W_*$ by definition.
Hence $b_{i-1}\le W_{i-1}L\le W_*L$ and $n_i=(d+1)b_{i-1}\le(d+1)LW_*$.
The first term in the bracket of \eqref{eq:src:12.1} is then at most $(1+E_*)W_*\cdot W_*L$, and the second at most $\max(W_i,n_i)^{\omega_0}\le((d+1)LW_*)^{\omega_0}$.
There are $t$ steps, and the factors $L$ and $(d+1)^{\omega_0}$ go into the polynomial factor.
By \cref{app:PJ:lem5}(iii) the circuit for $F/M$ is within the same bound.
\end{proof}

\subsubsection{Forms of degree six on short intervals}

\Cref{src:12.2:ex2} describes inputs with many forms of degree six, each on a short interval of the order of the variables, such that a constant number of tags are active at every step and the caps are constant.
Each form may have the full span of its derivatives of order three.
The next proposition carries out the exponent calculation for this family.
The number $W_*$ grows like a power of $t$ whose exponent increases with the degree bound $d$ only at the rate $\epsilon/6$, where $t^{\epsilon}$ is the number of forms.
So the cost of \cref{src:12.2}, the quotient circuit included, is a power of $t$ whose exponent grows with $d$ at a rate below $0.03$, while the number of coefficients of degree at most $d$ grows like $t^{d}$.

\begin{proposition}\label{app:PJ:sextic}
Let $\epsilon=1/16$, and fix integers $k_0,c\ge 1$ and constants $C_v,C_1,C_S>0$.
Consider composed inputs in $t$ native variables, over a fixed field or over $\Z/M\Z$ with $L=t^{o(1)}$, with the following properties.
\begin{enumerate}[label=(\alph*)]
\item Every form has degree six, so that $h=J=6$, and there are $v\le C_vt^{\epsilon}$ forms.
\item Every form contains at most $C_1t^{1-\epsilon}$ of the native variables.
\item In the fixed order of the variables at most $k_0$ tags are active at every step, that is, $\abs{A_i}\le k_0$ for $1\le i\le t$.
\item Every cap satisfies $c_\ell\le c$, the degree bound $d$ is a multiple of six, and $S\le t^{C_S}$.
\end{enumerate}
Put $D=d/6$, and let $s_\ell$ be the number of variables of $g_\ell$.
Then the following hold.
\begin{enumerate}[label=(\roman*)]
\item $B_\ell\le 6L\binom{s_\ell+2}{3}\le L(C_1+2)^{3}t^{3(1-\epsilon)}$ for every tag $\ell$; over a field the factor $L$ is absent.
\item $E_i\le\sum_{\ell\in A_i}B_\ell(B_\ell+1)\le 2k_0L^{2}(C_1+2)^{6}t^{6(1-\epsilon)}$ for every step $i$.
\item $W_0\le(C_v+D)^{D}\,t^{\epsilon d/6}$ and $W_*\le C_d\,L^{k_0c}\,t^{\epsilon d/6+3(1-\epsilon)k_0c}$, where $C_d$ depends only on $d$, $k_0$, $c$, $C_v$ and $C_1$.
\item As $t\to\infty$ with $d$ fixed, the zero test of \cref{src:12.2} and the construction of the circuit for $F/M$ cost at most $t^{e(d)+o(1)}$, where
\[
  e(d)=\max\Bigl\{e_0,\ C_S+\frac{\epsilon d}{3},\ 1+6(1-\epsilon)+\frac{\epsilon d}{3}+6(1-\epsilon)k_0c,\ 1+\omega_0\Bigl(\frac{\epsilon d}{6}+3(1-\epsilon)k_0c\Bigr)\Bigr\}
\]
and $e_0$ is the exponent of $t$ in the preparation, which depends only on $C_S$.
\item The coefficients of $d$ in the last three entries of $e(d)$ are $1/48$, $1/48$ and $\omega_0/96<0.03$.
Hence there is $d_0$, depending only on $k_0$, $c$ and $C_S$, such that $e(d)\le d/2$ for every multiple $d\ge d_0$ of six.
For such $d$ the cost is at most $t^{d/2+o(1)}$, which is $o\bigl(\binom{t+d}{d}\bigr)$.
\end{enumerate}
\end{proposition}

\begin{proof}
For (i), fix a tag $\ell$ and a remaining degree $a\in\{1,\dots,5\}$.
A derivative $D^{\beta}g_\ell$ with $\abs{\beta}=6-a$ is zero unless $\beta$ is supported on the $s=s_\ell$ variables of $g_\ell$, so at most $\binom{s+5-a}{6-a}$ rows of the matrix of \cref{src:12.2:def2} are not zero.
All these derivatives are forms of degree $a$ in the variables of $g_\ell$, so at most $\binom{s+a-1}{a}$ columns are not zero.
In the proof of \cref{src:12.1} a zero row is never selected, and a zero column never produces a pivot: in the base case a zero column selects no row, and a column that is zero in $A$ stays zero in every residual and after every division by $g$.
So the number of selected generators of remaining degree $a$ is at most
\[
  \min\Bigl(\binom{s+5-a}{6-a},\ L\binom{s+a-1}{a}\Bigr)\le L\binom{s+2}{3},
\]
and without the factor $L$ over a field.
For the inequality: for $a=1,2$ we use the second entry and $s\le\binom{s+2}{3}$, $\binom{s+1}{2}\le\binom{s+2}{3}$; for $a=3$ either entry; for $a=4,5$ the first entry, $\binom{s+1}{2}$ and $\binom{s}{1}$.
With the top symbol, $B_\ell\le 1+5L\binom{s+2}{3}\le 6L\binom{s+2}{3}\le L(s+2)^{3}$, and $s\le C_1t^{1-\epsilon}$.

For (ii), an arrow of the shift at $x_i$ is a nonzero coefficient $r_{i,b,z',z}$ of a relation \eqref{eq:S17:local}.
If $x_i$ does not occur in $g_\ell$, then no derivative of $g_\ell$ contains $x_i$, every $D_{i,b}g_z$ with $b\ge 1$ is zero, and its coordinates are zero because zero rows have zero coordinates in \cref{src:12.1}.
So only tags whose form contains $x_i$ have arrows at $x_i$, and these tags lie in $A_i$.
For a generator $z$ of such a tag, the arrows with target $z$ go to distinct generators of the same tag of smaller remaining degree, or to the scalar, so there are at most $B_\ell+1$ of them.
Hence the tag has at most $B_\ell(B_\ell+1)\le 2B_\ell^{2}$ arrows at $x_i$, and (i) gives the bound.

For (iii) we use the bounds of \cref{src:12.2:ex2} with $J=6$, so that the $D$ there is $d/6$.
First,
\[
  W_0\le\binom{v+D}{D}\le(v+D)^{D}\le(C_vt^{\epsilon}+D)^{D}\le(C_v+D)^{D}t^{\epsilon D}.
\]
Next, for $c_\ell\le c$ and $B\ge 1$ we have $\binom{B+c_\ell}{c_\ell}\le(B+c_\ell)^{c_\ell}\le(B+c)^{c}$.
By (i), $B_\ell+c\le(C_2+c)Lt^{3(1-\epsilon)}$ with $C_2=(C_1+2)^{3}$.
The product over the at most $k_0$ active tags is at most $((C_2+c)L)^{k_0c}t^{3(1-\epsilon)k_0c}$.
So
\[
  W_i^{\circ}\le(C_v+D)^{D}\bigl((C_2+c)L\bigr)^{k_0c}\,t^{\epsilon d/6+3(1-\epsilon)k_0c}
\]
for every $i$, and the same bound holds for $W_*=\max(1,W_0,\max_iW_i^{\circ})$.

For (iv) we apply \cref{app:PJ:cor1}.
The preparation costs $\poly(S,t,6,\binom{t+6}{6},L)$ with absolute exponents; since $S\le t^{C_S}$, $\binom{t+6}{6}=O(t^{6})$ and $L=t^{o(1)}$, this is $t^{e_0+o(1)}$ with $e_0$ depending only on $C_S$.
By (iii), $\log(W_*S+t+2)=O_d(\log t)$, so the factor $\poly(d,6,L,\log(W_*S+t+2))$ is $t^{o(1)}$ for fixed $d$.
The three terms in the bracket of \cref{app:PJ:cor1} are, by (ii) and (iii),
\begin{align*}
  SW_0^{2}&\le t^{\,C_S+\epsilon d/3+o(1)},\\
  t(1+E_*)W_*^{2}&\le t^{\,1+6(1-\epsilon)+\epsilon d/3+6(1-\epsilon)k_0c+o(1)},\\
  tW_*^{\omega_0}&\le t^{\,1+\omega_0(\epsilon d/6+3(1-\epsilon)k_0c)+o(1)},
\end{align*}
where the factors $C_d$, $(C_v+D)^{D}$ and the powers of $L$ are $t^{o(1)}$.
This gives (iv).

For (v), with $\epsilon=1/16$ we have $\epsilon/3=1/48$ and $\omega_0\epsilon/6=\omega_0/96$, and $\omega_0=\log_2 7<2.81$ because $7^{100}<2^{281}$; so $\omega_0/96<0.0293$.
Let $K_0$ be the largest of $e_0$, $C_S$, $1+\tfrac{45}{8}(1+k_0c)$ and $1+\tfrac{45}{16}\omega_0k_0c$, where $6(1-\epsilon)=45/8$ and $3(1-\epsilon)=45/16$.
Then $e(d)\le K_0+0.03\,d$, and this is at most $d/2$ for $d\ge 3K_0$.
Since $\binom{t+d}{d}\ge t^{d}/d!$, we get $t^{d/2+o(1)}=o\bigl(\binom{t+d}{d}\bigr)$ for fixed $d\ge 1$.
\end{proof}

The family is not empty for a fixed $d$: if $v\ge D/c$, the product of $D$ of the forms, with each form used at most $c$ times, is an outer circuit of weighted degree $d$ whose caps are at most $c$.
When $v$ grows like $t^{\epsilon}$ this holds for all large $t$.
The forms themselves are arbitrary sextics on their sets of variables, without any restriction on the ranks of their derivatives, and the outer circuit may share gates and cancel terms in any way.

\subsubsection{Forms with a large set of derivatives}

In the family of \cref{app:PJ:sextic} a single form may have the full span of its derivatives of order three, and all the forms together may have very many derivatives.
The next proposition gives such forms explicitly.
We compare the moving arenas of \cref{src:12.2:def3} with the arena that is built from all positive derivatives of all the forms at every position.
For this comparison we call global arena the following object.
For each remaining degree $a$ with $1\le a\le 6$, the derivatives of order $6-a$ of all the forms of degree six together generate a module over the working ring, or span a space over a field.
We select generators of these modules by \cref{src:12.1}.
The symbols of the global arena are these generators, each of cost six, and its basis consists of all monomials in them of cost at most $d$, without caps.
The global arena is used at every cut, and its dimension is denoted by $W_{\mathrm{glob}}$.

\begin{proposition}\label{app:PJ:large-derivatives}
Let $\epsilon=1/16$ and let $\rho\ge 1$.
For each tag $\ell$ let
\[
  g_\ell=P_{\ell,1}P_{\ell,2}P_{\ell,3},\qquad P_{\ell,k}=\sum_{j=1}^{\rho}x_{\sigma(\ell,k,j)}\,x_{\tau(\ell,k,j)},
\]
where the $6\rho$ indices $\sigma(\ell,k,j)$ and $\tau(\ell,k,j)$ with $k\in\{1,2,3\}$ and $1\le j\le\rho$ are distinct, and different forms have disjoint sets of variables.
\begin{enumerate}[label=(\roman*)]
\item In every characteristic, the derivatives of order three of $g_\ell$ include the $\rho^{3}$ distinct monomials $x_{\tau(\ell,1,j_1)}x_{\tau(\ell,2,j_2)}x_{\tau(\ell,3,j_3)}$, each with coefficient one.
Hence over a field these derivatives span a space of dimension at least $\rho^{3}$, over $\Z/M\Z$ every set of generators of the module that they generate has at least $\rho^{3}$ elements, and $B_\ell\ge\rho^{3}+1$.
\item The derivatives of order three of all $v$ forms together need at least $v\rho^{3}$ generators.
\item $W_{\mathrm{glob}}\ge\binom{v\rho^{3}+D-1}{D}\ge(v\rho^{3}/D)^{D}$ with $D=d/6$.
If $v\ge c_2t^{\epsilon}$ and $\rho\ge c_1t^{1-\epsilon}$ for constants $c_1,c_2>0$, then $W_{\mathrm{glob}}\ge(c_2c_1^{3}/D)^{D}\,t^{(1/2-\epsilon/3)d}$.
The same lower bound holds for the arena of \cref{src:12.2:def3} in which every tag contributes all its positive generators at every cut, provided all caps are at least one and $v\ge D$.
\item Suppose that $v\ge c_2t^{\epsilon}$ and $c_1t^{1-\epsilon}\le\rho\le C_1t^{1-\epsilon}/6$ for constants $c_1,c_2,C_1>0$, that the variables are ordered form by form, and that the outer circuit satisfies (d) of \cref{app:PJ:sextic}.
Then the hypotheses of \cref{app:PJ:sextic} hold with $k_0=1$, and for every multiple $d\ge d_0$ of six the cost of \cref{src:12.2} is at most $t^{d/2+o(1)}$.
On the other hand, the bound that the argument of \cref{app:PJ:cor1} gives with the global arena in place of the moving arenas contains the term $tW_{\mathrm{glob}}^{\omega_0}$, and $\omega_0(1/2-\epsilon/3)>1.34$, so this term is at least a constant times $t^{1.34d}$ and exceeds $\binom{t+d}{d}\le(t+d)^{d}$ for large $t$.
\end{enumerate}
\end{proposition}

\begin{proof}
For (i), write $\sigma_k=\sigma(\ell,k,j_k)$ and $\tau_k=\tau(\ell,k,j_k)$, and let $\beta=e_{\sigma_1}+e_{\sigma_2}+e_{\sigma_3}$.
By definition $D^{\beta}g_\ell$ is the coefficient of $y_{\sigma_1}y_{\sigma_2}y_{\sigma_3}$ in $g_\ell(x+y)$.
The variable $x_{\sigma_k}$ occurs only in $P_{\ell,k}$, and there only in the term $x_{\sigma_k}x_{\tau_k}$.
In $P_{\ell,k}(x+y)$ the terms that contain $y_{\sigma_k}$ and no other $y_{\sigma_{k'}}$ are $y_{\sigma_k}x_{\tau_k}$ and $y_{\sigma_k}y_{\tau_k}$, and only the first has no further variable $y$.
Hence $D^{\beta}g_\ell=x_{\tau_1}x_{\tau_2}x_{\tau_3}$, with coefficient one over the integers and so in every characteristic.
Different triples $(j_1,j_2,j_3)$ give different monomials, since the indices $\tau(\ell,k,j)$ are distinct.
Over a field, distinct monomials are linearly independent, which gives the dimension.
Over $\Z/M\Z$, let $p$ be a prime that divides $M$.
Reduction modulo $p$ maps the module generated by the derivatives onto a subspace of a vector space over $\F_p$ that contains $\rho^{3}$ distinct unit vectors.
A set of generators of the module maps onto a spanning set of this subspace, so it has at least $\rho^{3}$ elements.
\Cref{src:12.1} returns rows of the matrix of derivatives that generate all its rows, so tag $\ell$ has at least $\rho^{3}$ positive generators of remaining degree three, besides its top symbol.

For (ii), the monomials of (i) for different forms are distinct, because the forms have disjoint sets of variables.
The derivatives of order three of all the forms therefore generate a module that contains $v\rho^{3}$ distinct unit vectors, and the argument of (i) applies.

For (iii), the global arena has at least $v\rho^{3}$ symbols of remaining degree three, each of cost six, and every monomial of degree $D$ in them has cost $d$.
There are $\binom{N+D-1}{D}$ such monomials in $N$ symbols, and
\[
  \binom{N+D-1}{D}=\prod_{k=1}^{D}\frac{N+D-k}{k}\ge\prod_{k=1}^{D}\frac{N}{D}=\Bigl(\frac{N}{D}\Bigr)^{D}.
\]
With $N\ge v\rho^{3}\ge c_2c_1^{3}t^{3-2\epsilon}$ we get $W_{\mathrm{glob}}\ge(c_2c_1^{3}/D)^{D}t^{(3-2\epsilon)D}$, and $(3-2\epsilon)D=(1/2-\epsilon/3)d$.
For the arena in which every tag contributes all its positive generators at every cut, choose $D$ distinct tags and one generator of remaining degree three from each of them.
These products are distinct monomials of cost $d$ that respect caps of at least one, and there are at least $\binom{v}{D}\rho^{3D}\ge(v/D)^{D}\rho^{3D}$ of them, which is the same bound.

For (iv), every form has $6\rho\le C_1t^{1-\epsilon}$ variables, and when the variables of each form are consecutive in the order, the only tag active at step $i$ is the tag of the form that contains $x_i$.
So (a) to (d) of \cref{app:PJ:sextic} hold with $k_0=1$; for (a) we use that the $6\rho v$ variables are distinct, so $v\le t/(6\rho)\le t^{\epsilon}/(6c_1)$.
\Cref{app:PJ:sextic}(v) gives the bound $t^{d/2+o(1)}$.
For the global arena, the argument of \cref{app:PJ:cor1} bounds the selection at one step by $((d+1)LW_{\mathrm{glob}})^{\omega_0}$ and so produces the term $tW_{\mathrm{glob}}^{\omega_0}$.
By (iii) this term is at least a constant depending on $d$ times $t^{1+\omega_0(1/2-\epsilon/3)d}$.
With $\epsilon=1/16$ we have $1/2-\epsilon/3=23/48$, and $\omega_0>2.8$ because $2^{14}<7^{5}$, so $\omega_0\cdot 23/48>2.8\cdot 23/48>1.34$.
Since $\binom{t+d}{d}\le(t+d)^{d}\le(2t)^{d}$ for $t\ge d$, the term exceeds $\binom{t+d}{d}$ for all large $t$.
\end{proof}

The comparison in (iv) is between two sufficient bounds for the same algorithmic idea.
With the global arena the a priori bound, which uses only $b_i\le W_{\mathrm{glob}}L$, is worse than enumerating all coefficients, and with the moving arenas it is far below that number.
It is not a lower bound for other algorithms on these polynomials.

\subsubsection{Projection onto profiles}

The proof of \cref{src:12.3} chooses the hash family so that $(r-1)\delta<1/4$, and it states that the primes, the number of hashes, the number of oracle calls and the sizes of the lifted circuits are polynomial in the parameters.
The next lemma gives explicit values.
We use the notation of \cref{sec:src:12.3}; in particular $H=\ceil{\log_2(B+1)}$, and the prime bound $p_j=O(j\log(j+1))$ for the $j$th prime is the one used there.

\begin{lemma}\label{app:PJ:lem7}
\begin{enumerate}[label=(\roman*)]
\item In part (i) of \cref{src:12.3}, take $K=8rH+1$ and $p_0=8rk+1$.
Then $(r-1)\delta<1/4$, and the $K$ smallest primes above $p_0$ are all at most
\[
  P=O\bigl((p_0+K)\log(p_0+K+1)\bigr)=\widetilde{O}\bigl((r+1)(k+\log(B+2)+1)\bigr).
\]
The family has at most $KP$ hashes.
\item In part (ii), with a cap $r'$ on the remaining profiles, one repetition of the peeling uses at most $2(r'+1)(\ceil{\log_2 p}+1)$ calls of the zero oracle to find the active bins of a hash with prime $p$, so $O(KP(r+1)\log(P+1))$ calls for the whole family.
The auxiliary primes can be taken to be the first $H$ primes; they are at most $Q=O((H+1)\log(H+2))$, and their product exceeds $B$.
The purity tests of one repetition use $O(rk(H+1)\log(Q+1))$ calls.
For one cap there are at most $\ceil{\log_2(r+1)}+1$ repetitions, and doubling the cap from one gives $O(\log(R+2))$ caps, where $R$ is the number of occupied profiles.
\item With classical cyclic convolution, the single lift of the source has $O(SP^{2})$ gates and the double lift $O(SP^{2}Q^{2})$ gates, and all certified components together have $O(r(SP^{2}+r))$ gates.
Every circuit given to the oracle is a lift of the source, possibly restricted to a set of bins or sub-bins, minus certified components, so its size is polynomial in $S$, $k$, $r$ and $\log(B+2)$.
\end{enumerate}
\end{lemma}

\begin{proof}
For (i), $H/K<1/(8r)$ and $(k-1)/p_0<1/(8r)$, so $\delta<1/(4r)$ and $(r-1)\delta<1/4$.
At most $p_0$ primes are below $p_0$, so the $K$ smallest primes above $p_0$ are among the first $p_0+K$ primes, and each of them is at most $C(p_0+K)\log(p_0+K+1)$ by the prime bound.
Since $p_0+K=O(r(k+H)+1)$ and $H\le\log_2(B+2)+1$, this is $\widetilde{O}((r+1)(k+\log(B+2)+1))$.
The deterministic sieve up to $P$ takes time polynomial in $P$.
Every prime $p$ of the family contributes $p\le P$ hashes.

For (ii), the active bins of a hash are found by binary subdivision of the index set $\{0,\dots,p-1\}$ of the bins.
An index range is tested by one call on the sum of its bins.
A range that is zero is discarded, a nonzero range of one index is an active bin, and a nonzero range of more indices is split into two halves, each of which is tested.
At every depth of the subdivision at most as many ranges are nonzero as there are active bins, and the search is aborted as soon as $r'+1$ active bins have been found.
So at most $r'+1$ ranges of each of the $\ceil{\log_2 p}+1$ depths are split, and each split costs two calls.
For the purity test of a nonzero bin, a coordinate $j$ and an auxiliary prime $q$, the sub-bins are indexed by $\{0,\dots,q-1\}$.
We test the two halves of the current range of sub-bins.
If both are nonzero, the bin is not pure.
If one is zero, every sub-bin in it is zero, because components of different profiles have disjoint monomials, and we continue with the other half; both halves cannot be zero, since their sum is the nonzero current range.
This takes at most $2\ceil{\log_2 q}$ calls, and at the end exactly one sub-bin is nonzero.
The product of the first $H$ primes is at least $2^{H}>B$, and the $H$th prime is $O(H\log(H+1))$.
A repetition tests at most $r$ active bins of the selected hash, $k$ coordinates and $H$ auxiliary primes.
If the cap holds, every repetition certifies at least half of the remaining profiles, so after $j$ repetitions at most $r/2^{j}$ remain, and none remain after $\ceil{\log_2(r+1)}$ repetitions; one more repetition tests that the residual is zero.
The caps $1,2,4,\dots$ stop at the first cap that is at least $R$, so they are at most $2\max(1,R)$, and there are $O(\log(R+2))$ of them.

For (iii), a lift replaces every gate of the source by an array of $p$ entries, or of $pq$ entries for the double lift.
A sum costs $p$ additions and a product is a cyclic convolution of $p^{2}$ products, or $p^{2}q^{2}$ for the double lift.
A certified component is a coordinate of a lift of the original source minus the components certified before in the same bin, which are at most $r$, so each component costs one lift, shared among the components of the same hash, and $O(r)$ further gates.
The components are certified in at most $r$ different hashes, which gives $O(r(SP^{2}+r))$.
A circuit given to the oracle sums at most $P$ coordinates of a lift, or $PQ$ coordinates of a double lift, and subtracts at most $r$ certified components selected by their profile labels.
The hash values of the grades cost a polynomial in $k$, $\log P$ and the bit lengths of the grades.
\end{proof}

\subsubsection{Energies}

The main text computes the bucket energies of \cref{src:12.3:def3} for a sum of partition products by the contraction of \cref{src:11.3:thm2}, carried out over a cyclic algebra.
\Cref{src:11.3:thm2} states its bit bound for a fixed integer algebra of finite rank, while here the rank of the algebra is $p$ or $pq$ and grows with the hash family.
The next lemma gives the computation with the bit lengths.

\begin{lemma}\label{app:PJ:lem8}
Let $F=\sum_{a=1}^{N}T_a$ be a sum of explicit partition products on $d$ groups of alphabet size at most $m$, whose blocks have at most $(1-\eta)d$ groups for a fixed $\eta>0$.
Assume that the entries of the tables are integers or Gaussian integers, and the weights $\omega_i$ nonnegative integers, all of at most $\lambda$ bits.
Let grades and energies be as in \cref{src:12.3:def3}, and let $h$ be a hash of the family with prime $p$, $j$ a grade coordinate and $q$ an auxiliary prime.
Then the arrays $\mathcal{E}_h$ and $\mathcal{E}_{h,j,q}$ are computed exactly in bit time
\[
  \poly\bigl(N,d,p,q,\lambda,\log(2m)\bigr)\,m^{(1-\epsilon)d},
\]
where $\epsilon>0$ depends only on $\eta$.
Rational or complex rational entries and rational weights are first multiplied by common positive integers; this multiplies all energies by one positive integer and changes no comparison between them, and $\lambda$ is then the bit length after this scaling.
\end{lemma}

\begin{proof}
Let $\mathcal{R}$ be the commutative ring $\Z[\mathrm{i}][Z,Y]/(Z^{p}-1,Y^{q}-1)$, where $\mathrm{i}^{2}=-1$; for $\mathcal{E}_h$ we omit $Y$, and for real entries we omit $\mathrm{i}$.
It is free over $\Z$ with the basis $\mathrm{i}^{e}Z^{c}Y^{c'}$, $e\in\{0,1\}$, $0\le c<p$, $0\le c'<q$, of $2pq$ elements.
We store an element as the array of its $2pq$ integer coordinates.
A sum costs $2pq$ additions.
A product is a cyclic convolution with $O(p^{2}q^{2})$ multiplications and additions of integers, and if the coordinates of the two factors have at most $\beta_1$ and $\beta_2$ bits, those of the product have at most $\beta_1+\beta_2+\log_2(2pq)+1$ bits.

For a group $i$ and a label $u_i$, let $g_i(u_i)\in\Z^{k}$ be the grade of the label, and put
\[
  \varphi_i(u_i)=\omega_i(u_i)\,Z^{h(g_i(u_i))}\,Y^{(g_i(u_i))_j\bmod q}\in\mathcal{R}.
\]
The hash $h$ is additive modulo $p$, so $h(\pi(u))\equiv\sum_ih(g_i(u_i))\pmod p$, and $\pi(u)_j\equiv\sum_i(g_i(u_i))_j\pmod q$.
Hence
\[
  \prod_{i=1}^{d}\varphi_i(u_i)=\omega(u)\,Z^{h(\pi(u))}\,Y^{\pi(u)_j\bmod q}.
\]
Fix an ordered pair $(a,b)$ of terms, with partitions $\pi_a$ and $\pi_b$ and tables $f_{a,B}$ and $f_{b,B'}$.
Attach $\varphi_i$ to the block of $\pi_a$ that contains $i$, that is, replace $f_{a,B}$ by the table $f'_{a,B}(u_B)=f_{a,B}(u_B)\prod_{i\in B}\varphi_i(u_i)$ with values in $\mathcal{R}$, on the same scope.
Replace $f_{b,B'}$ by its complex conjugate.
The contraction \eqref{eq:S16a:contraction} of the two partition products with these tables is
\[
  X_{a,b}=\sum_{u}\omega(u)\,T_a[u]\,\overline{T_b[u]}\,Z^{h(\pi(u))}\,Y^{\pi(u)_j\bmod q}.
\]
Since $\abs{F[u]}^{2}=\sum_{a,b}T_a[u]\overline{T_b[u]}$, the sum of $X_{a,b}$ over all $N^{2}$ ordered pairs is
\[
  \sum_u\omega(u)\abs{F[u]}^{2}Z^{h(\pi(u))}Y^{\pi(u)_j\bmod q}=\sum_{c,c'}\mathcal{E}_{h,j,q}[c,c']\,Z^{c}Y^{c'},
\]
and its coefficients are the bucket energies; without $Y$ we get $\mathcal{E}_h$.
The cross terms with $a\neq b$ are included, so the result is the energy of the sum and not the sum of the energies of the terms.

By \cref{src:11.3:thm3}, two partitions whose blocks have at most $(1-\eta)d$ groups have density of free triples at least $\eta^{3}/3$.
So \cref{src:11.3:thm2} computes $X_{a,b}$ with $\poly(d)\,m^{(1-\epsilon)d}$ operations of $\mathcal{R}$, where $\epsilon>0$ depends only on $\eta$, and the reading of the tables is included.
That theorem works over every commutative ring and uses no division.

It remains to bound the bit lengths, by the argument of the proof of \cref{src:11.3:thm2}.
An entry of one of the three matrices of that proof is a product of at most $2d$ table entries, one from each block of the two partitions, at fixed labels.
Every $f'_{a,B}(u_B)$ is a Gaussian integer times a monomial $Z^{c}Y^{c'}$, and so is every entry of the three matrices, with an integer part of at most $\beta_0=3d\lambda$ bits, since each block contributes one table entry and the weights of its groups.
In the recursion of Strassen's algorithm on matrices of side $n\le m^{d}$, padded to a power of two, the linear forms at one of the $\ceil{\log_2 n}$ levels are sums of two blocks and add at most one bit, a product at the leaves adds $\log_2(2pq)+1$ bits to the sum of the bit lengths of its factors, and the combination of the seven products into a block is a sum of at most four of them and adds at most two bits at each level.
So the entries of the product of two of the matrices have at most $2\beta_0+4\ceil{\log_2 n}+\log_2(2pq)+1$ bits.
The pairing with the third matrix adds at most $\beta_0+\log_2(2pq)+2\log_2 n+O(1)$ bits, the sum over the at most $m^{d}$ assignments of the remaining groups adds $d\log_2 m$ bits, and the sum over the $N^{2}$ pairs adds $2\log_2 N$ bits.
All integers therefore have $O(d\lambda+d\log(2m)+\log(pq)+\log N)$ bits, and every operation of $\mathcal{R}$ costs $\poly(p,q,d,\lambda,\log(2m),\log N)$ bit operations.
Summing over the $N^{2}$ pairs gives the bound.

For the scaling, multiply every table by the least common multiple of the denominators of its entries, then multiply one table of every term by the integer that makes the products of these factors equal for all terms, and multiply every weight $\omega_i$ by the least common multiple of its denominators.
Then $F$ is multiplied by one positive integer $\Delta$ and $\omega(u)$ by one positive integer $\Theta$, and every energy by $\Delta^{2}\Theta$.
\end{proof}

The main text mentions a second way to compute the same arrays, for terms given as tensor tree networks, by elimination of variables along an order that is supplied and checked.
The next lemma gives this computation in detail.
We use the tensor tree networks of \cref{sec:src:7.4}, with the $d$ groups as physical slots of alphabet size at most $m$ and with bonds of width at most $w$.

\begin{lemma}\label{app:PJ:lem9}
Let $F=\sum_{a=1}^{N}T_a$ be a sum of tensor tree networks on the $d$ groups, with integer or Gaussian integer local tensors and nonnegative integer weights of at most $\lambda$ bits, with possibly different layouts.
Let $h$, $j$, $q$ and $\mathcal{R}$ be as in \cref{app:PJ:lem8}, and put $D=\max(2,w,m)$.
For an ordered pair $(a,b)$ of terms consider the following variables and factors: the bond indices of $T_a$, a separate copy of the bond indices of $T_b$, and the $d$ physical labels, which the two terms share; the local tensors of $T_a$, the complex conjugates of the local tensors of $T_b$, and the arrays $\varphi_i(u_i)$ of \cref{app:PJ:lem8}, one for each physical label.
Let $V$ be the number of these variables; it is at most $d$ plus the numbers of bonds of the two trees, and it is $O(d)$ when the trees have $O(d)$ vertices.
Suppose that an order of the variables is supplied, and let $\kappa_{a,b}$ be the largest number of neighbours that a variable has in the graph of the current scopes when it is eliminated.
\begin{enumerate}[label=(\roman*)]
\item The order and $\kappa_{a,b}$ are checked in time polynomial in $V$.
\item Elimination along the order computes the element $X_{a,b}$ of \cref{app:PJ:lem8} with $O(V^{2}D^{\kappa_{a,b}+1})$ operations of $\mathcal{R}$, and all integers have $O(V\lambda+V\log(D+pq))$ bits.
\item The arrays $\mathcal{E}_h$ and $\mathcal{E}_{h,j,q}$ are computed in bit time $\poly(N,V,p,q,\lambda,\log D)\sum_{a,b}D^{\kappa_{a,b}+1}$, where $V$ is the largest number of variables of a pair.
\end{enumerate}
\end{lemma}

\begin{proof}
A pair has $V$ variables and at most $V+d$ factors, one local tensor at each vertex of the two trees and one array $\varphi_i$ for each slot, since a tree has one more vertex than bonds.
Every local tensor depends on at most three bond indices and possibly one physical label, and every factor $\varphi_i$ on one physical label.
The graph of the scopes has the variables as vertices, and two variables are adjacent when some factor depends on both.

For (i), we follow the order on the graph: when a variable is eliminated, its current neighbours are joined pairwise, and the variable is removed.
The largest number of neighbours met in this way is $\kappa_{a,b}$, and the simulation takes time polynomial in the number of variables.

For (ii), the algorithm keeps a list of factors, each an array over $\mathcal{R}$ indexed by the labels of the variables in its scope.
To eliminate a variable $x$, multiply all factors whose scope contains $x$ into one array on the union of their scopes, and sum this array over the labels of $x$.
The union consists of $x$ and its current neighbours, so it has at most $\kappa_{a,b}+1$ variables and the array has at most $D^{\kappa_{a,b}+1}$ entries.
The new factor depends on the neighbours of $x$, which are now joined pairwise, so the scopes stay those of the simulation in (i).
By the distributive law,
\[
  \sum_{x}\prod_{\text{all factors}}=\Bigl(\prod_{\text{factors without }x}\Bigr)\cdot\sum_{x}\prod_{\text{factors with }x},
\]
so the sum, over the labels of the variables that are not yet eliminated, of the product of the current factors does not change.
After the last variable this product is a single element of $\mathcal{R}$, and it is the sum over all labels of all variables of the product of all original factors.
Summing over the bond indices gives the entries of the two networks, and summing over the physical labels then gives $X_{a,b}$, as in \cref{app:PJ:lem8}.
Each elimination multiplies at most $O(V)$ factors at each of at most $D^{\kappa_{a,b}+1}$ labels, which gives the count of operations over $V$ eliminations.

An entry of an intermediate factor is a sum, over the labels of the variables already eliminated into it, of products of entries of distinct original factors, since the multiplication step uses each factor once and every factor is used in one elimination step only.
So the absolute value of each integer coordinate is at most the product of the bounds of the original factors involved, times the number $D^{V}$ of labelings summed over, times $(2pq)^{O(V)}$ for the convolutions in $\mathcal{R}$.
Its logarithm is at most the sum of the bit lengths of the $O(V)$ original factors plus $O(V\log(D+pq))$.

For (iii), the sum of $X_{a,b}$ over all ordered pairs gives the arrays, as in \cref{app:PJ:lem8}, and every operation of $\mathcal{R}$ costs $\poly(p,q)$ operations on integers of the length found in (ii).
The order and its width are measured for each pair separately.
No bound on the width of the union of all layouts is used.
\end{proof}

The next lemma collects the parameters of \cref{src:12.4}, the convention for the median, and the count of the work that the proof of \cref{src:12.4} summarizes.

\begin{lemma}\label{app:PJ:lem10}
\begin{enumerate}[label=(\roman*)]
\item In part (i) of \cref{src:12.4}, take $K\ge 16H/\theta$ and $p_0\ge\max(k+1,16(k-1)/\theta)$.
Then $\delta\le\theta/8$, the primes have size $\widetilde{O}((k+\log(B+2)+1)/\theta)$, and apart from the bucket arrays the algorithm uses a number of arithmetic operations, comparisons and Chinese remainder steps that is polynomial in $k$, $\log(B+2)$ and $1/\theta$, on numbers of the length of the energies.
\item In part (ii), take $K\ge 8rH/\epsilon^{2}$ and $p_0\ge\max(k+1,8r(k-1)/\epsilon^{2})$, so that $\delta\le\epsilon^{2}/(4r)$, or the same with $r^{2}$ in place of $r$ for the guarantee on the sum of the errors.
The weighted median of the observed energies on the set $G_\pi$ of hashes that isolate a target $\pi$ is the smallest observed energy $x_\pi$ such that the hashes $h\in G_\pi$ with observed energy at most $x_\pi$ have weight at least half the weight of $G_\pi$.
Every such hash has leakage at most $2\mu_\pi$, where $\mu_\pi$ is the mean leakage on $G_\pi$.
\item The greedy choice of part (ii) stops after at most $\ceil{\log_{8/5}r}+1$ hashes.
With the convolution of \cite[Theorem~2]{CK87} the outputs form a shared circuit of size $\widetilde{O}\bigl(S(r+1)(k+\log(B+2)+1)/\epsilon^{2}\bigr)$, with $r^{2}+1$ in place of $r+1$ for the guarantee on the sum, and with classical convolution of size $O(SP^{2}\log(r+2))$, where $P$ is the largest prime.
\end{enumerate}
\end{lemma}

\begin{proof}
For (i), $H/K\le\theta/16$ and $(k-1)/p_0\le\theta/16$, so $\delta\le\theta/8$.
As in \cref{app:PJ:lem7}(i), the $K$ smallest primes above $p_0$ have size $O((p_0+K)\log(p_0+K+1))$, and we may take $K$ and $p_0$ of order $(H+1)/\theta$ and $(k+1)/\theta$.
The family has at most $KP$ hashes.
The total energy is the sum of the energies of the bins of any hash, so every hash has at most $1/\theta$ bins of energy at least $\theta E$.
For an inspected bin $c$ of a hash $h$, a grade coordinate $j$ and an auxiliary prime $q$, a residue with strict majority satisfies $\mathcal{E}_{h,j,q}[c,c']>\mathcal{E}_h[c]/2$, and at most one residue $c'$ can do so; we find it by scanning the $q$ residues.
There are $k$ coordinates and at most $H$ auxiliary primes, and the Chinese remainder theorem recovers each coordinate in its interval of length at most $B$, because the product of the auxiliary primes exceeds $B$.
This gives at most $KP/\theta$ candidates.
For each candidate the minimum $u_\pi$ over the $KP$ hashes needs $KP$ evaluations of hashes and comparisons.
All these numbers are polynomial in $k$, $\log(B+2)$ and $1/\theta$.

For (ii), the bound on $\delta$ follows as in (i).
Let $g_\pi\ge 3/4$ be the weight of $G_\pi$, and for $h\in G_\pi$ write the observed energy of the bin of $\pi$ as $E_\pi+\ell_h$, where the leakage $\ell_h\ge 0$ comes from profiles outside $T$.
Let $\mu_\pi$ be the weighted mean of $\ell_h$ on $G_\pi$, which is at most $\delta E_{\mathrm{tail}}/g_\pi\le(4/3)\delta E_{\mathrm{tail}}$, as in the proof of \cref{src:12.4}.
If $\mu_\pi=0$, every hash of $G_\pi$ of positive weight has $\ell_h=0$, and $x_\pi=E_\pi$.
Otherwise suppose that $x_\pi-E_\pi>2\mu_\pi$.
By the minimality of $x_\pi$, the hashes of $G_\pi$ with observed energy smaller than $x_\pi$ have weight smaller than $g_\pi/2$, so the hashes with $\ell_h\ge x_\pi-E_\pi$ have weight larger than $g_\pi/2$.
Markov's inequality bounds this weight by $g_\pi\mu_\pi/(x_\pi-E_\pi)<g_\pi/2$, a contradiction.
Hence every hash of $G_\pi$ with observed energy at most $x_\pi$ has leakage at most $x_\pi-E_\pi\le 2\mu_\pi\le(8/3)\delta E_{\mathrm{tail}}$, and these hashes have weight at least $g_\pi/2\ge 3/8$.
The median needs no knowledge of $E_\pi$, because $E_\pi$ shifts all observed energies of $G_\pi$ by the same amount.

For (iii), at each step of the greedy choice the average, over the hash distribution, of the number of unassigned targets for which the hash is good is at least $3/8$ of the number of unassigned targets, so some hash attains this.
After $s$ steps at most $(5/8)^{s}r$ targets remain unassigned, and none remain once $(5/8)^{s}r<1$.
Every chosen hash costs one cyclic lift of the source, with arrays of length at most $P$.
With the convolution of \cite[Theorem~2]{CK87} a lift has $\widetilde{O}(SP)$ gates, and $P=\widetilde{O}((r+1)(k+\log(B+2)+1)/\epsilon^{2})$ by the choice of $K$ and $p_0$ and the argument of \cref{app:PJ:lem7}(i); the number $O(\log(r+2))$ of lifts goes into the logarithmic factors.
With classical convolution a lift has $O(SP^{2})$ gates.
\end{proof}

The last lemma on energies makes precise the obstruction in \cref{src:12.3:rem2} for procedures that only observe whether sums of profile components vanish.

\begin{lemma}\label{app:PJ:lem11}
Let $J\ge 2$, let $\pi_1,\dots,\pi_J$ be distinct profiles and $x^{\alpha_1},\dots,x^{\alpha_J}$ monomials of these profiles, and for $C>0$ and $1\le s\le J$ let
\[
  F_s=C\,x^{\alpha_s}+\sum_{l\neq s}x^{\alpha_l}
\]
over $\Q$.
Consider a deterministic procedure whose only access to its input is to ask, for sets $\Pi$ of profiles, whether $\sum_{\pi\in\Pi}F_\pi=0$.
Then the procedure receives the same answers for all $F_s$, and if it outputs a list of fewer than $J$ profiles, there is an $s$ such that the list omits $\pi_s$, although $\pi_s$ carries the fraction $C^{2}/(C^{2}+J-1)$ of the energy of $F_s$.
\end{lemma}

\begin{proof}
For every $s$ and every $l$ the component of $F_s$ on $\pi_l$ is a nonzero multiple of $x^{\alpha_l}$, and the components on all other profiles are zero.
Components on distinct profiles have disjoint monomials, so $\sum_{\pi\in\Pi}(F_s)_\pi=0$ if and only if $\Pi$ contains none of $\pi_1,\dots,\pi_J$.
This answer does not depend on $s$ or on $C$.
A deterministic procedure that receives the same answers asks the same questions and gives the same output for all $F_s$.
If its list has fewer than $J$ profiles, some $\pi_s$ is not in it.
With the standard coefficient energy, $\pi_s$ has energy $C^{2}$ in $F_s$, and the total energy is $C^{2}+J-1$.
\end{proof}

For $C^{2}$ much larger than $J$ almost all the energy of $F_s$ sits on $\pi_s$.
This concerns one interface of observation only; it is not a lower bound for procedures that read coefficients or compute energies, such as those of \cref{src:12.4}.

\subsubsection{Contractions and integer repairs}

The proof of \cref{src:12.5} derandomizes the colouring by conditional expectations and says that each step needs a fixed number of explicit alternatives.
It also states the numerical value $\beta_4<0.965$ without computing it.
The next lemma gives both.

\begin{lemma}\label{app:PJ:lem12}
In the proof of \cref{src:12.5} the following hold.
\begin{enumerate}[label=(\roman*)]
\item Given the forbidden colours and tie permutations fixed so far, the conditional expectation of the sum of the four squared deviations is a sum over ordered pairs of groups and over the four classes of terms, each of which is an average over at most $36\cdot 9^{q}$ equally likely completions.
The at most $qd+d$ random choices can be fixed one at a time, each to a value that does not increase this conditional expectation, with $\poly(d)\,9^{q}$ operations on rationals whose denominators divide $36\cdot 9^{q}$.
The colouring found in this way satisfies $\sum_{j=0}^{3}(\abs{C_j}-\mu_j)^{2}\le 4d(1+qh)$, where $\mu_0=(1-\gamma_q)d$ and $\mu_1=\mu_2=\mu_3=\gamma_qd/3$.
\item $\gamma_4=5/9$ and $\beta_4=4/9+(5/27)\log_2 7<521/540<0.965$.
\end{enumerate}
\end{lemma}

\begin{proof}
For (i), let $X_x^{j}$ be the indicator that the group $x$ lies in the class $C_j$, where $j=0$ is the class of bad groups.
Then
\[
  \sum_{j=0}^{3}\bigl(\abs{C_j}-\mu_j\bigr)^{2}=\sum_{j=0}^{3}\Bigl(\sum_{x,y}X_x^{j}X_y^{j}-2\mu_j\sum_xX_x^{j}+\mu_j^{2}\Bigr),
\]
and its conditional expectation is obtained by replacing every product $X_x^{j}X_y^{j}$ and every $X_x^{j}$ by its conditional probability.
The class of a group is determined by the forbidden colours of its $q$ incident blocks and by its tie permutation.
So the probability that $x$ and $y$ both lie in $C_j$ depends on at most $2q$ forbidden colours and on two permutations of three colours.
Those of them that are not yet fixed are independent and uniform, so the conditional probability is an average over at most $3^{2q}\cdot 6^{2}=36\cdot 9^{q}$ equally likely completions, and its denominator divides this number.
There are $O(d^{2})$ ordered pairs and four classes, so one conditional expectation costs $O(d^{2}9^{q})$ operations.
Each product has at most $d$ blocks, so there are at most $qd$ forbidden colours and $d$ tie permutations to fix.
The conditional expectation before a choice is the average of its values after the choice over the three, or six, possible values, so the smallest of these values is at most the current one.
At the start the conditional expectation is the sum of the variances of the four sizes, which is at most $4d(1+qh)$ by the proof of \cref{src:12.5}.
At the end every choice is fixed, and the conditional expectation is the value of the sum for the colouring that was found.

For (ii),
\[
  \gamma_4=3\Bigl(\frac23\Bigr)^{4}-3\Bigl(\frac13\Bigr)^{4}=\frac{48-3}{81}=\frac59,\qquad
  \beta_4=1-\Bigl(1-\frac{\omega_0}{3}\Bigr)\frac59=\frac49+\frac{5}{27}\,\omega_0 .
\]
Since $7^{100}<2^{281}$, we have $\omega_0=\log_2 7<281/100$, so
\[
  \beta_4<\frac49+\frac{5}{27}\cdot\frac{281}{100}=\frac{1200+1405}{2700}=\frac{521}{540},
\]
and $521/540<0.965$ because $0.965\cdot 540=521.1$.
\end{proof}

The proof of \cref{src:12.6} gives the bound on the bit length in part (ii) through determinant bounds without computing it, and part (iii) uses the bound $H$ for libraries of partition products without saying what it is.
The next lemma gives the explicit numbers.

\begin{lemma}\label{app:PJ:lem13}
Let $U$, $V$, $a$, $b$, $M$, $R$ and $H$ be as in \cref{src:12.6}.
\begin{enumerate}[label=(\roman*)]
\item In part (i), if the coordinates of the fixed integer vector $b$ have at most $\beta$ bits and the rows are indexed by the $m^{d}$ label tuples, then every entry of $G$ has absolute value smaller than $m^{d}R^{2}2^{2\beta+4H}$.
\item In part (ii), let $T$ be an integer matrix with at most $R$ rows and at most $R$ columns, with entries of absolute value smaller than $2^{H}$, and let $s$ be its rank.
If the system $Tx=0$, $x\equiv c\pmod M$ has an integer solution, then it has an integer solution all of whose coordinates have absolute value at most $s!\,R\,2^{sH}M$.
This number has $O\bigl(R(H+\log(R+2))+\log(M+2)\bigr)$ bits.
\item In part (iii), suppose that every column of $U$ and of $V$ is a partition product $c\prod_Bf_B$ with scopes of at most $h$ groups, whose scalar $c$ and table entries have at most $B_0$ bits.
Then $H\le(d+1)B_0$.
The verifier computes
\[
  \sum_u\bigl((Ua')[u]\,(Vb')[u]\bigr)^{2}=\sum_{i,i',l,l'}a'_ia'_{i'}b'_lb'_{l'}\,Z_{i,i',l,l'},\qquad Z_{i,i',l,l'}=\sum_uU_i[u]\,U_{i'}[u]\,V_l[u]\,V_{l'}[u],
\]
with at most $R^{4}$ summed products of four partition products, and its bit time is
\[
  \poly\bigl(R,d,B_0,\log M,\log(2m)\bigr)\bigl(m^{h}+m^{\beta_4d+O(\sqrt{dh}+1)}\bigr).
\]
For $h=o(d)$ the factor that depends on $m$ is $m^{(\beta_4+o(1))d}$, with $\beta_4<0.965$.
\end{enumerate}
\end{lemma}

\begin{proof}
For (i), $\abs{V_l[u]}<2^{H}$ and $b$ has at most $R$ coordinates, so $\abs{B[u]}<R\,2^{\beta+H}$.
Then $\abs{G_{ii'}}\le\sum_uB[u]^{2}\abs{U_i[u]}\abs{U_{i'}[u]}<m^{d}R^{2}2^{2\beta+2H}2^{2H}$.

For (ii), if $s=0$ then $T=0$, and the vector of the residues of $c$ in $[0,M-1]$ is a solution.
Let $s\ge 1$.
Choose $s$ independent rows of $T$ and, in them, $s$ columns whose $s\times s$ minor $T_P$ is nonsingular, with determinant $\Delta\neq 0$.
Let $T_F$ be the submatrix of the chosen rows and the other columns, and split the coordinates as $x=(x_P,x_F)$ accordingly.
A rational vector satisfies the chosen rows if and only if
\[
  x_P=-\Delta^{-1}\operatorname{adj}(T_P)\,T_F\,x_F .
\]
Let $x$ be an integer solution with $x\equiv c$.
Choose an integer vector $k$ such that $x'_F=x_F-M\abs{\Delta}k$ has all coordinates in $[0,M\abs{\Delta}-1]$, and put $x'_P=-\Delta^{-1}\operatorname{adj}(T_P)T_Fx'_F$.
Then
\[
  x'_P-x_P=\Delta^{-1}\operatorname{adj}(T_P)\,T_F\,M\abs{\Delta}k=\pm M\operatorname{adj}(T_P)\,T_F\,k ,
\]
an integer vector divisible by $M$.
So $x'$ is an integer vector with $x'\equiv x\equiv c\pmod M$.
It satisfies the chosen rows, and every other row of $T$ is a rational combination of them because $T$ has rank $s$, so $Tx'=0$.
By the expansion of a determinant into $s!$ products, $\abs{\Delta}\le s!\,2^{sH}$, and every entry of $\operatorname{adj}(T_P)$ has absolute value at most $(s-1)!\,2^{(s-1)H}$.
The free coordinates satisfy $0\le x'_F<M\abs{\Delta}\le s!\,2^{sH}M$.
For a pivot coordinate,
\[
  \abs{x'_{P,i}}\le\frac{1}{\abs{\Delta}}\sum_{l}\abs{\operatorname{adj}(T_P)_{il}}\sum_{k'}\abs{(T_F)_{lk'}}\,\abs{x'_{F,k'}}\le\frac{1}{\abs{\Delta}}\cdot s\,(s-1)!\,2^{(s-1)H}\cdot R\,2^{H}\cdot M\abs{\Delta}=s!\,R\,2^{sH}M .
\]
Since $s\le R$, the bit length is at most $s\log_2 s+sH+\log_2 R+\log_2 M+1$, which is $O(R(H+\log(R+2))+\log(M+2))$.
In the proof of \cref{src:12.6}(ii) this is applied to the chosen rows of $U$ in $S_1$ and of $V$ in $S_2$, which are at most $R$ rows in at most $R$ columns.

For (iii), an entry $U_i[u]=c\prod_Bf_B(u_B)$ is a product of at most $d+1$ integers of at most $B_0$ bits, since a partition of the $d$ groups has at most $d$ blocks, so $\abs{U_i[u]}<2^{(d+1)B_0}$, and the same holds for $V$.
By (ii), an input that admits a repair has one whose coordinates have $O(R((d+1)B_0+\log(R+2))+\log(M+2))$ bits.
The verifier reads these coordinates and checks the congruences in time polynomial in their length and in $\log M$.
Expanding the squares gives the displayed sum, with at most $R^{4}$ terms.
Each $Z_{i,i',l,l'}$ is the summed coefficientwise product of $q=4$ partition products with scopes of at most $h$ groups, which \cref{src:12.5} computes with $\poly(d)(m^{h}+m^{\beta_4d+O(\sqrt{dh}+1)})$ ring operations, with polynomial bit overhead in $d$, $B_0$ and $\log(2m)$.
Each value has absolute value smaller than $m^{d}2^{4(d+1)B_0}$, so the final combination with the coordinates of $a'$ and $b'$ costs a polynomial in $R$, $d$, $B_0$, $\log M$ and $\log m$.
For $h=o(d)$ we have $m^{h}=m^{o(d)}$ and $\sqrt{dh}=o(d)$, which gives the last assertion, and $\beta_4<0.965$ by \cref{app:PJ:lem12}.
\end{proof}

\Cref{src:12.4:ex1} shows that the product of two integer lifts of parity and its complement in the affine library has an entry of magnitude $\Omega(n^{2})$, by taking a threshold equal to a small constant multiple of $n$.
The next lemma gives an explicit threshold.

\begin{lemma}\label{app:PJ:lem14}
In \cref{src:12.4:ex1}, let $r\ge n/2$ be the number of indices in the chosen set, so that the chain has $r+1$ points.
For every pair of integer lifts of $A$ and $D$ in the affine library, some point of the chain has both values of absolute value at least $\floor{r/5}$, and so the product has absolute value at least $\floor{r/5}^{2}\ge\floor{n/10}^{2}$ there.
\end{lemma}

\begin{proof}
Let $u_k$ and $v_k$ be the slopes of the two lifts.
They are odd, so they are not zero.
On the chain, a step changes one chosen bit $k$ in the direction that increases the first form, which changes the first form by $\abs{u_k}\ge 1$ and the second by $\pm\abs{v_k}$, with the sign of $u_kv_k$, which is the same for all chosen indices.
So the two sequences of values along the chain are strictly monotone sequences of integers.
Such a sequence takes every integer value at most once, so it has at most $2K+1$ points of absolute value at most $K$.
Put $K=\floor{r/5}-1$.
If $K<0$, then $\floor{r/5}=0$ and there is nothing to prove.
Otherwise the points at which one of the two values has absolute value at most $K$ number at most
\[
  2(2K+1)=4\floor{r/5}-2<r+1 ,
\]
so at some point of the chain both values have absolute value at least $K+1=\floor{r/5}$.
Since $r\ge n/2$, we have $\floor{r/5}\ge\floor{n/10}$.
\end{proof}

\section{Four partitions, magnitudes and slabs: complete proofs}\label{sec:app:PK}

This appendix gives the proofs that four remarks of \cref{sec:src:17,sec:src:18} leave to the companion supplement, and it says which claims of those remarks the supplied material does not prove.
The remarks concern three separate questions.
The first is the constant in the saving for joint moments of four balanced products.
\Cref{src:17.2} proves the saving with the constant $1/84$, and \cref{src:17.2:rem1,src:18.1:rem1} mention the larger constants $1/15$, for splits that are balanced, and $1/8$, for splits with exactly half of the groups on each side.
The second is the passage from the magnitude bound of \cref{src:18.2} to circuits over $\C$, which \cref{src:18.1:rem2} sketches.
The third is the cancellation of large summands of low rank across two and three cuts, mentioned in \cref{src:18.2:rem1}.

The larger constants come from another way of organizing the computation of a moment.
The eight factor tables are multiplied together two at a time along a binary tree, and the cost of the tree is governed by the coordinates that each intermediate table no longer carries.
\Cref{app:PK:carving} proves this bound on the cost and describes the claim that every balanced configuration admits a tree in which, on every edge, the table no longer carries at least a fraction $1/15$ of the coordinates.
The claim rests on a computer certificate that is not among the material supplied with this paper, and \cref{app:PK:gap1} says what is missing.
\Cref{sec:app:PK:exponents} proves what would follow from the claim: the exponents $\gamma'/15$ and $\gamma'/8$ in place of $\eta=\gamma'/84$.
None of the theorems of the main text depends on it.

\Cref{sec:app:PK:circuits,app:PK:variants} contain the results on circuits.
They need no new verifier.
A circuit is converted into a sum of balanced products as in \cref{sec:src:16}, we bound the magnitudes of the factor tables, and \cref{src:18.2} applies with the exponent $\eta$ proved in the main text.
For syntactically multilinear circuits the bound comes from parse trees.
For circuits of unrestricted topology it comes from the constant terms of the gates, and branching programs and border circuits follow from the same two arguments.

\Cref{app:PK:slabs} proves the estimates for slabs.
For two crossing cuts, the huge part of one component can be removed by a projection whose rank is linear in the rank that is eliminated.
For the three pairings of four cells the same holds once a count of the large singular values of the slabs is available, and we prove such a count.
On the star on five cells only an exact count of ranks and some special counts are proved, and we state what remains open there.

\subsection{Contraction along trees and the carving thresholds}\label{app:PK:carving}

The proof of \cref{src:17.2} chooses three blocks of coordinate groups by hand.
Here we consider all ways of multiplying the tensors of a joint moment together, two at a time, and we measure each way by one number.
We keep the setting of \cref{src:17.2}, with $k$ products in place of four.
Let $k\ge 2$, let the index set be $[m]^d$ with $N=m^d$, and let $I_1,\dots,I_k\subseteq[d]$ be sets of groups.
For $t\le k$ let $g_t$ be a table on the groups in $I_t$ and $h_t$ a table on the groups in $I_t^c$.
The joint moment of the $k$ products is
\begin{equation}\label{eq:PK:moment}
M=\sum_{u\in[m]^d}\ \prod_{t=1}^k g_t(u_{I_t})\,h_t(u_{I_t^c}).
\end{equation}
We call the $2k$ tables $g_1,h_1,\dots,g_k,h_k$ the tensors of the moment.

\begin{definition}\label{app:PK:def1}
As in the proof of \cref{src:17.2}, the signature of a group $\kappa\in[d]$ is the vector $a\in\{0,1\}^k$ whose $t$-th bit is $1$ if $\kappa\in I_t$ and $0$ otherwise.
The groups with signature $a$ form the atom of $a$, and its mass $\mu(a)$ is its number of groups divided by $d$.
The masses are nonnegative and sum to one, and we call the function $\mu$ the configuration of the moment.
For $0<\theta\le 1/2$ the configuration is $\theta$-balanced if, for every $t\le k$, the atoms whose $t$-th bit is $1$ have total mass between $\theta$ and $1-\theta$.
The atom of $a$ is incident to the $k$ tensors that depend on its groups, namely to $g_t$ for the indices $t$ with $a_t=1$ and to $h_t$ for those with $a_t=0$.
\end{definition}

The splits produced by \cref{src:16.6} have between $d/3$ and $2d/3$ groups on each side, so the configurations of their moments are $1/3$-balanced.
Splits with exactly $d/2$ groups on each side, as in the degree cut for branching programs of \cref{src:16.14}, give configurations that are $1/2$-balanced.
We use the same words for any function $\mu\ge 0$ on $\{0,1\}^k$ of total mass one, whether or not it comes from a moment.

\begin{definition}\label{app:PK:def2}
A contraction tree for $k$ products is a tree whose leaves are the $2k$ tensors and whose other vertices all have degree three.
Removing an edge $e$ divides the leaves into two sides.
An atom is uncut by $e$ if the tensors incident to it lie all on one side, and the uncut mass $\operatorname{unc}(e)$ is the total mass of the atoms that are uncut by $e$.
An edge at a leaf is a leaf edge, and the other edges are internal.
\end{definition}

A contraction tree for $k$ products has $2k-3$ internal edges.
A leaf edge separates one tensor, say $g_t$, from all the others.
Every atom is incident to $k\ge 2$ tensors, so no atom has $g_t$ as its only tensor.
Hence the atoms uncut by this edge are those not incident to $g_t$, which are the atoms with $t$-th bit $0$.
In a $\theta$-balanced configuration every leaf edge therefore has uncut mass at least $\theta$.

The tree prescribes an order of multiplication.
We process it from the leaves upwards, multiply at each vertex the two tables that arrive from below, and sum out every atom whose tensors are then all present.
An atom that is uncut by an edge is not an index of the table that travels along that edge: either all its tensors lie below the edge, and the atom has been summed out, or none does, and the atom has not yet appeared.
So the table on an edge $e$ has $m^{d(1-\operatorname{unc}(e))}$ entries, and a large uncut mass on every edge keeps all tables small.
With fast matrix multiplication one obtains the following bound.
In it $\omega'$ and $\gamma'=3-\omega'$ are as in \cref{src:16.5,src:17.2}, and the ring is assumed to admit the estimates for rectangular matrix products of \cref{src:16.5}.

\begin{lemma}\label{app:PK:lem1}
Let $\mathcal T$ be a contraction tree for $k$ products and let $\tau$ be the least uncut mass of an edge of $\mathcal T$, leaf edges included.
Then the joint moment \eqref{eq:PK:moment} can be computed with $O_k\bigl(m^{(1-\gamma'\tau)d}\bigr)$ ring operations.
\end{lemma}

The proof makes the description above exact.
At each vertex the multiplication is one matrix product for every value of the indices that stay open, and the saving of fast matrix multiplication is governed by the smallest of three numbers of groups.
These three numbers are, up to the groups that do not take part, the uncut masses of the three edges at the vertex.

\begin{proof}
Choose an edge $e_0$ of $\mathcal T$, subdivide it by a new vertex $r$, and regard $r$ as the root.
For a vertex $z$ let $S(z)$ be the set of tensors at the leaves below $z$, with $z$ itself if $z$ is a leaf.
An atom is open at $z$ if some, but not all, of its tensors lie in $S(z)$, and closed at $z$ otherwise.
For $z\ne r$ the edge from $z$ to its parent separates $S(z)$ from the other tensors, so the total mass of the atoms closed at $z$ is the uncut mass of an edge of $\mathcal T$: of $e_0$ if the parent is $r$, and of the edge from $z$ to its parent otherwise.
Hence this mass is at least $\tau$.
At the root $S(r)$ contains all tensors, and all atoms are closed.

For each vertex $z$ we compute the table $T_z$, which is indexed by the groups of the atoms open at $z$: it is the product of the tensors in $S(z)$, summed over all groups of the atoms whose tensors lie all in $S(z)$.
The product of the tensors in $S(z)$ depends only on these two kinds of atoms, so $T_z$ is well defined.
At a leaf every incident atom is open, because $k\ge 2$, and $T_z$ is the tensor itself.
At the root no atom is open and $T_r$ is the moment $M$.

Let $z$ be a vertex that is not a leaf, with children $z_1$ and $z_2$, so that $S(z)$ is the disjoint union of $S(z_1)$ and $S(z_2)$.
We sort the atoms that are open at $z_1$ or at $z_2$ into four classes.
\begin{itemize}
\item Class $c$: open at $z_1$, at $z_2$ and at $z$.
\item Class $s$: open at $z_1$ and at $z_2$, closed at $z$.
\item Class $a$: open at $z_1$ and closed at $z_2$.
\item Class $b$: open at $z_2$ and closed at $z_1$.
\end{itemize}
An atom of class $a$ is open at $z$.
Indeed, it has a tensor in $S(z_1)$, so being closed at $z_2$ it has no tensor in $S(z_2)$, and being open at $z_1$ it has a tensor outside $S(z_1)$, hence outside $S(z)$.
In the same way the atoms of class $b$ are open at $z$.
The atoms closed at both children are not affected by the step at $z$: their tensors lie all in $S(z_1)$, or all in $S(z_2)$, or all outside $S(z)$.
So the atoms open at $z_1$ are those of the classes $c,s,a$, those open at $z_2$ are those of the classes $c,s,b$, and those open at $z$ are those of the classes $c,a,b$.
Write $u_c,u_s,u_a,u_b$ for the indices of the groups in the atoms of the four classes.
Then
\[
T_z(u_c,u_a,u_b)=\sum_{u_s}T_{z_1}(u_c,u_s,u_a)\,T_{z_2}(u_c,u_s,u_b).
\]
Let $\abs{a}$ denote the number of groups in the atoms of class $a$, and similarly for the other classes.
For a fixed value of $u_c$ the sum is the product of a matrix with $m^{\abs{a}}$ rows and $m^{\abs{s}}$ columns and a matrix with $m^{\abs{s}}$ rows and $m^{\abs{b}}$ columns.
By the estimate for rectangular products in the proof of \cref{src:16.5} it costs $O\bigl(m^{\abs{a}+\abs{s}+\abs{b}-\gamma'\min(\abs{a},\abs{s},\abs{b})}\bigr)$ ring operations, and over all values of $u_c$ the step at $z$ costs $O(m^x)$ with
\[
x=\abs{c}+\abs{a}+\abs{s}+\abs{b}-\gamma'\min(\abs{a},\abs{s},\abs{b}).
\]

Let $\rho d=d-(\abs{c}+\abs{a}+\abs{s}+\abs{b})\ge 0$ be the number of groups in the remaining atoms.
The atoms closed at $z_1$ have $\rho d+\abs{b}$ groups, those closed at $z_2$ have $\rho d+\abs{a}$, and those closed at $z$ have $\rho d+\abs{s}$.
Each of these three numbers is $d$ times the closed mass at a vertex, which is at least $\tau$, or equal to one at the root.
Hence $\rho d+\min(\abs{a},\abs{s},\abs{b})\ge\tau d$, and since $\gamma'\le 1$,
\[
x=d-\rho d-\gamma'\min(\abs{a},\abs{s},\abs{b})\le d-\gamma'\bigl(\rho d+\min(\abs{a},\abs{s},\abs{b})\bigr)\le(1-\gamma'\tau)d .
\]
The rooted tree has $2k-1$ vertices that are not leaves, so the whole computation costs $O_k\bigl(m^{(1-\gamma'\tau)d}\bigr)$ ring operations.
\end{proof}

For $k=2$ the four cells of \cref{src:16.5} are the atoms, and \cref{app:PK:lem1} gives the saving $\gamma'/3$, which is at most the saving $(1+\gamma')/6$ of \cref{src:16.5}: the bound gives up a share $1-\gamma'$ of the groups that do not take part in a step.
The lemma is useful for $k=3$ and $k=4$, where no cycle of matrices is available.
It reduces the moment to a question about configurations alone.

\begin{definition}\label{app:PK:def3}
Let $k\ge 2$ and $0<\theta\le 1/2$.
A number $V$ is a carving threshold for $k$ products and balance $\theta$ if every $\theta$-balanced configuration on $\{0,1\}^k$ has a contraction tree all of whose internal edges have uncut mass at least $V$.
\end{definition}

\begin{corollary}\label{app:PK:cor1}
Let $V\le\theta$ be a carving threshold for $k$ products and balance $\theta$.
Then every joint moment \eqref{eq:PK:moment} of $k$ products whose configuration is $\theta$-balanced can be computed with $O_k(N^{1-\gamma'V})$ ring operations, in a ring as in \cref{app:PK:lem1}.
\end{corollary}

\begin{proof}
Choose a tree for the configuration of the moment as in \cref{app:PK:def3}.
Its internal edges have uncut mass at least $V$, and its leaf edges at least $\theta\ge V$, so the least uncut mass $\tau$ of an edge is at least $V$.
\Cref{app:PK:lem1} gives the cost $O_k(m^{(1-\gamma'\tau)d})$, which is $O_k(N^{1-\gamma'V})$.
\end{proof}

\begin{remark}\label{app:PK:rem1}
It has been claimed that the following values are carving thresholds: $1/6$ for three products and $1/15$ for four products when the balance is $1/3$, and $1/4$ for three products and $1/8$ for four products when the balance is $1/2$.
It has also been claimed that the four values are the best possible for contraction trees.
By \cref{app:PK:cor1} the value $1/15$ would give the cost $O(N^{1-\gamma'/15})$ for the joint moment of \cref{src:17.2}, against the cost $O(N^{1-\gamma'/84})$ proved there.
The argument of \cref{src:17.2} with heavy atoms is of another kind: it reads off three blocks from two heavy atoms, or factors the sum in one remaining case, and it gives no contraction tree for a general configuration.
The claimed values are not proved in this paper.
Their proof is a computer certificate, described in \cref{app:PK:rem2}, and the certificate is not among the supplied material, see \cref{app:PK:gap1}.
\end{remark}

\begin{remark}\label{app:PK:rem2}
The claimed proof of a carving threshold $V$ for $k$ products and balance $\theta$ is a finite case split over the polytope $P$ of $\theta$-balanced configurations.
For a contraction tree $f$ and an internal edge $e$ of $f$ let $u_{f,e}\in\{0,1\}^{2^k}$ be the indicator vector of the atoms uncut by $e$, so that $\operatorname{unc}(e)=u_{f,e}\cdot\mu$.
A node of the case split is a finite list $(f_1,e_1),\dots,(f_r,e_r)$ of trees, each with one of its internal edges.
It stands for the region of the configurations $\mu\in P$ at which, for every $i$, the edge $e_i$ has the least uncut mass among the internal edges of $f_i$.
The root of the case split is the empty list, whose region is $P$.
An inner node names one tree $f$ and has $2k-3$ children, obtained by appending $(f,e)$ for each internal edge $e$ of $f$.
The regions of the children cover the region of the node, because some internal edge of $f$ has the least uncut mass.

A leaf of the case split carries one of two kinds of certificate.
The first kind is a combination with nonnegative rational coefficients of the linear inequalities that define the region of the leaf and of the inequalities $u_{f_i,e_i}\cdot\mu\le t$, for $i\le r$, in an additional variable $t$, which yields $t\ge V$.
By weak duality of linear programming it shows that the largest of the numbers $u_{f_i,e_i}\cdot\mu$ is at least $V$ on the region.
On the region, $u_{f_i,e_i}\cdot\mu$ is the least uncut mass of an internal edge of $f_i$, so one of the trees $f_i$ has all its internal edges of uncut mass at least $V$.
The second kind is a combination of the defining inequalities, as in the lemma of Farkas, that shows the region to be empty.
Since the regions of the leaves cover $P$, a complete case split with valid certificates at all its leaves proves that $V$ is a carving threshold.

A checker of such a case split verifies that every inner node names a binary tree on the $2k$ tensors, that is, $2k-3$ splits of the tensors that are pairwise compatible and have at least two tensors on each side; that the children of the node are the appended lists; and the certificate of every leaf, in exact rational arithmetic.
The case splits were reported to have been found by a search in floating point, a branch and bound with the best tree at the optimum of a linear program as the branching object, and to have been verified by a separate checker in exact rational arithmetic that does not use the search.
The reported numbers of inner nodes and leaves are $17$ and $35$ for $(k,\theta,V)=(3,1/3,1/6)$, $3648$ and $14593$ for $(4,1/3,1/15)$, $12$ and $25$ for $(3,1/2,1/4)$, and $1314$ and $5257$ for $(4,1/2,1/8)$; all leaves were reported to verify with an exact margin at least zero.
A proof of this kind is an exhaustive case analysis over a continuous family, not a finite test at sample points.
What one has to trust is the checker and its rational arithmetic.
\end{remark}

\begin{remark}\label{app:PK:rem3}
The claim that $1/6$ and $1/15$ cannot be improved rests on two explicit configurations with balance $1/3$.
For three products they are
\[
\mu(111)=\mu(100)=\mu(010)=\tfrac16,\qquad \mu(001)=\tfrac12 ,
\]
and for four products
\begin{gather*}
\mu(1111)=\mu(1001)=\mu(0101)=\tfrac3{15},\qquad \mu(1100)=\tfrac2{15},\\
\mu(1110)=\mu(1000)=\mu(0100)=\mu(0011)=\tfrac1{15},
\end{gather*}
all other atoms being empty.
For four products the atoms with $t$-th bit $1$ have masses $2/3$, $2/3$, $1/3$ and $2/3$ for $t=1,2,3,4$, and for three products $1/3$, $1/3$ and $2/3$, so both configurations are $1/3$-balanced.
At the first configuration every contraction tree has an internal edge of uncut mass at most $1/6$, and at the second one of uncut mass at most $1/15$, and these values are attained.
This is a finite computation in exact arithmetic over the $105$ contraction trees for three products and the $10395$ for four products, and it can be repeated from the data above.
No such configuration is given for the balance $1/2$.
The optimality is not used anywhere.
\end{remark}

\begin{remark}\label{app:PK:gap1}
\Cref{src:17.2:rem1} states that a sharper bound replaces $1/84$ by $1/15$ in the general balanced case, that this bound uses an explicit finite certificate, and that $1/84$ is not optimal.
\Cref{src:18.1:rem1} mentions the exponents $\gamma'/15$ for general balance and $\gamma'/8$ for exact balance.
The supplied material proves \cref{app:PK:lem1,app:PK:cor1}, which reduce these statements to the claims that $1/15$ and $1/8$ are carving thresholds for four products with the balances $1/3$ and $1/2$, and it gives the data of \cref{app:PK:rem3}.
What is missing is the proof of these two carving thresholds.
The written sources state the claim, the form of the certificate and its sizes, but they contain none of the case splits.
The certificate files are named there \texttt{cert\_k3.json}, \texttt{cert\_k4.json}, \texttt{cert\_k3\_half.json} and \texttt{cert\_k4\_half.json}, with the checker \texttt{check\_carve.py}, in an archive \texttt{lb\_checks\_round3\_2026-11-22.zip}.
This archive is not among the source archives supplied with the paper, and the inventory of the supplied material lists it as not recovered.
So the thresholds $1/15$ and $1/8$ cannot be checked from the supplied material, and the assertion that $1/84$ is not optimal depends on the same claim.
We do not use them: the statements that would follow from them are proved in \cref{app:PK:exponents} under the corresponding hypothesis.
No lower bound of the main text depends on them.
\end{remark}

\subsection{Exponents that follow from the carving thresholds}\label{sec:app:PK:exponents}

The constant $\eta=\gamma'/84$ of \cref{src:17.4,src:17.5,src:18.2} enters these results only through the cost of a joint moment of four products.
If the carving thresholds of \cref{app:PK:rem1} hold, \cref{app:PK:cor1} lowers this cost, and the proofs of the main text go through with the larger constant.
We state this as a conditional result and check that nothing else in those proofs depends on the value $1/84$.

\begin{proposition}\label{app:PK:exponents}
Let $\omega'$ and $\gamma'=3-\omega'$ be as in \cref{src:17.2}.
\begin{enumerate}[label=(\roman*)]
\item Suppose that $1/15$ is a carving threshold for four products and balance $1/3$.
Then the joint moment of \cref{src:17.2} can be computed with $O(N^{1-\gamma'/15})$ ring operations, and \cref{src:17.4}, \cref{src:17.5} and \cref{src:18.2} hold with $\eta=\gamma'/15$ in place of $\eta=\gamma'/84$.
In particular the charged size $\max(s,b)$ in parts (i) and (ii) of \cref{src:17.5} then has exponent at least $\gamma'/90$ up to slack.
\item Suppose that $1/8$ is a carving threshold for four products and balance $1/2$, and let $n$ be even.
Then the conclusion of \cref{src:18.2} holds with $\eta=\gamma'/8$ for sums of real products whose splits have exactly $n/2$ groups on each side, and with $2s$ in place of $s$ for complex products of this kind.
The same holds on $d$ slots of size $2^n$, for even $d$ and splits of the slots with $d/2$ slots on each side, with $dn$ in place of $n$.
\end{enumerate}
\end{proposition}

\begin{proof}
(i) The four splits $I_1,\dots,I_4$ of \cref{src:17.2} have between $d/3$ and $2d/3$ groups on each side, so the configuration of their joint moment is $1/3$-balanced in the sense of \cref{app:PK:def1}.
Since $1/15\le 1/3$, \cref{app:PK:cor1} with $k=4$, $\theta=1/3$ and $V=1/15$ gives the cost $O(N^{1-\gamma'/15})$.
This is the first assertion.

The number $\eta$ enters the proofs of \cref{src:17.4,src:17.5,src:18.2} in three ways, and in no other.
\begin{enumerate}[label=(\alph*)]
\item It is the exponent in the cost $O(N^{1-\eta})$ of one quadruple of products in the fourth moment.
The same bound is used for the third moment, by adjoining a fourth product of two tables with all entries equal to one, across any balanced split, as in the paragraph after \cref{src:17.2}.
\item It enters through the inequality $(2+\omega')/6<1-\eta$, which shows that the pairings of two products, computed by \cref{src:16.5}, cost no more than the fourth moment.
\item It enters through the inequality $2/3\le 1-\eta$, which shows that tabulating, guessing and reading the factor tables, which have at most $m^{\lfloor 2d/3\rfloor}$ entries, cost no more than the fourth moment.
\end{enumerate}
Indeed, \cref{src:17.4} states the cost of the fourth moment as $S^4N^{1-\eta}$ and the cost of the pairings and of the tabulation separately.
The proof of \cref{src:17.5} uses (b) and (c) to absorb these two costs and the cost of the guess into the bound $n^{O(1)}(b+1)s^5\,2^{(1-\eta)n}$, and its parts (ii) and (iii) in the same way.
The proof of \cref{src:18.2} uses (a) for the fourth and the third moment, and (b) and (c) for the quadratic system $Q_n$ and for the factor lists of length at most $2^{2n/3}$.

With $\eta=\gamma'/15$ the cost in (a) is what we have just proved; for the third moment the adjoined product keeps the configuration $1/3$-balanced, so the same bound applies.
The inequality (b) reads $(1+\gamma')/6>\gamma'/15$, which holds since $15+15\gamma'>6\gamma'$.
The inequality (c) holds since $\gamma'/15\le 1/15<1/3$.
Hence the proofs of \cref{src:17.4,src:17.5,src:18.2} go through without change with $\gamma'/15$ in place of $\gamma'/84$.
The last assertion follows as at the end of the proof of \cref{src:17.5}: $(b+1)s^5\le 2\max(b,s)^6$ when $\max(b,s)\ge 1$, so a bound $(b+1)s^5>2^{(\gamma'/15-\epsilon)n}$ gives $\max(s,b)>2^{(\gamma'/90-\epsilon)n}$ after the slack is adjusted, and likewise in the fixed degree case.

(ii) Now the verifier of \cref{src:18.2} guesses splits with exactly $n/2$ groups on each side.
A quadruple of such products has a $1/2$-balanced configuration, and \cref{app:PK:cor1} with $k=4$, $\theta=1/2$ and $V=1/8$ bounds its cost by $O(N^{1-\gamma'/8})$.
For the third moment we adjoin the product of two tables with all entries equal to one across a split with $n/2$ groups on each side, which keeps the configuration $1/2$-balanced.
The inequality (b) reads $(1+\gamma')/6>\gamma'/8$, which holds since $8+8\gamma'>6\gamma'$.
The inequality (c) holds since $\gamma'/8\le 1/8<1/3$.
The soundness of the verifier does not depend on the splits that it guesses, by \cref{src:18.1}, and its completeness only needs that the splits of the hypothesized description are among those it may guess.
So the proof of \cref{src:18.2} goes through with $\gamma'/8$ in place of $\gamma'/84$, for real products and, through real parts, for complex products.
On $d$ slots the same argument applies with $dn$ in place of $n$, as in \cref{src:18.2}.
\end{proof}

The rank form of \cref{src:18.2}, with components across arbitrary balanced cuts, is covered by (i) and not by (ii), since its components need not have exactly balanced cuts.
With the threshold $1/4$ for three products and balance $1/2$, the third moment would also become cheaper, but (ii) does not need this.

\begin{remark}\label{app:PK:rem4}
The statements with the exponents $\gamma'/15$ and $\gamma'/8$ depend on the following results.
\begin{enumerate}[label=(\alph*)]
\item The claims that $1/15$ and $1/8$ are carving thresholds for four products with the balances $1/3$ and $1/2$.
They rest on the computer certificate of \cref{app:PK:rem2}, which is not in the supplied material, see \cref{app:PK:gap1}.
\item \Cref{app:PK:lem1} and \cref{app:PK:cor1}, proved above.
\item The estimates for rectangular matrix products of \cref{src:16.5}, which require that the ring admits the fixed bilinear algorithm used there.
\item The verifiers of \cref{src:17.4} and \cref{src:18.2} with the certificates of \cref{src:17.1,src:18.1}, and the hierarchy argument of \cref{sec:src:16.5}, which rests on \cref{src:16.1,src:16.2,src:16.4}.
\end{enumerate}
Only (a) is not proved in this paper.
The statements with $\gamma'/84$ proved in the main text use (c) and (d) and the elementary \cref{src:17.2} in place of (a) and (b); they do not depend on (a).
\end{remark}

\subsection{Circuits over the complex numbers}\label{sec:app:PK:circuits}

\Cref{src:18.2} is a statement about sums of balanced products whose factor tables have entries of bounded magnitude.
To apply it to a circuit we convert the circuit into such a sum by the constructions of \cref{sec:src:16} and bound the entries of the factor tables.
The constructions do not depend on the ring of scalars.
The bounds come from parse trees: the coefficients of a syntactically multilinear circuit are sums over few parse trees of products of few scalars.
This subsection carries out the sketch of \cref{src:18.1:rem2} for syntactically multilinear circuits, and \cref{app:PK:variants} treats three other models.

In this subsection and the next, a circuit over $\C$ has gates for addition, subtraction and multiplication, each with two inputs, and leaves labelled by variables or by complex numbers.
A gate below which there is no variable leaf computes a constant.
As in \cref{src:18.1:rem2} we assume that every such gate has been replaced by a leaf that carries its value.
So every gate that is not a leaf has a variable leaf below it.
The size $s$ counts the gates of the circuit in this form, leaves included, and the leaves that carry numbers are the scalar leaves.
We write $p\le s$ for the number of gates for addition and subtraction, and $f_v$ for the polynomial computed at a gate $v$.

\begin{definition}\label{app:PK:def4}
Let $v$ be a gate of a circuit.
A parse tree of $v$ is a rooted tree whose vertices are labelled by gates, defined by induction on the depth of $v$.
If $v$ is a leaf, its only parse tree is a single vertex labelled $v$.
If $v$ is a sum or a difference, a parse tree of $v$ consists of a root labelled $v$, a choice of one of the two inputs of $v$, and a parse tree of the gate at that input, attached below the root.
If $v$ is a product, a parse tree of $v$ consists of a root labelled $v$ with two subtrees attached below it, a parse tree of each of the two inputs.
The value of a parse tree is the product of the labels of its leaves, multiplied by $-1$ once for every difference at which the subtracted input is chosen.
\end{definition}

\begin{lemma}\label{app:PK:lem2}
Let $C$ be a circuit in the form above and $v$ a gate of $C$.
\begin{enumerate}[label=(\roman*)]
\item The polynomial $f_v$ is the sum of the values of the parse trees of $v$; this holds for scalars in any commutative ring.
\item If $C$ is syntactically multilinear, then in every parse tree of $v$ each gate that is not a leaf labels at most one vertex.
A parse tree has at most $s+1$ leaves, and $v$ has at most $2^p$ parse trees.
\item If $C$ is syntactically multilinear and its scalar leaves have absolute value at most $2^b$, with $b\ge 0$, then
\[
\norm{f_v}_1\le\Pi:=2^{\,p+b(s+1)} .
\]
\end{enumerate}
\end{lemma}

\begin{proof}
(i) We use induction on the depth of $v$.
For a leaf the claim is clear.
If $v$ is a sum of $u$ and $w$, its parse trees are those of $u$ and those of $w$, each with a new root, and the values are unchanged, so the sum of the values is $f_u+f_w=f_v$.
For a difference the parse trees through the subtracted input change sign, which gives $f_u-f_w$.
If $v$ is a product, its parse trees correspond to pairs of parse trees of $u$ and of $w$, and the value of a pair is the product of the values, so the sum is $f_uf_w$.

(ii) Suppose that a gate $x$ that is not a leaf labels two vertices of a parse tree of $v$.
Neither vertex lies below the other, since otherwise the circuit would contain a directed path from $x$ to itself.
Let $y$ be the label of their lowest common ancestor in the parse tree.
The two vertices lie below different children of this ancestor, so $y$ is a product of two gates $u$ and $w$, and $x$ lies below both $u$ and $w$ in the circuit.
The gate $x$ has a variable leaf below it, which then lies below both inputs of the product $y$.
This contradicts syntactic multilinearity.

In a parse tree every vertex that is not a leaf has one or two children, and the number of leaves is one more than the number of vertices with two children.
These vertices are labelled by distinct gates that are not leaves, so there are at most $s$ of them, and the parse tree has at most $s+1$ leaves.
A parse tree of $v$ is determined by the inputs it chooses at the sums and differences that label its vertices, and each of these gates labels at most one vertex.
So the map that sends a parse tree to its choices, extended by the first input at the other sums and differences, is one to one into a set of $2^p$ elements.

(iii) By (ii), a parse tree has at most $s+1$ scalar leaves, so its value is a monomial times a number of absolute value at most $2^{b(s+1)}$.
By (i) and (ii), $\norm{f_v}_1$ is at most the number of parse trees times this bound, which is at most $2^p\,2^{b(s+1)}$.
\end{proof}

Next we bound the factor tables of the balanced products that a syntactically multilinear circuit yields.
The tables of the gates are bounded by \cref{app:PK:lem2}.
The cofactors of \cref{src:16.6} are sums over paths through the circuit, and a bound by the number of paths would be exponential in the depth.
Here we write a cofactor as a sum over parse trees of the output that contain a given gate, which brings us back to the count of parse trees.

\begin{lemma}\label{app:PK:lem3}
Let $C$ be a syntactically multilinear circuit over $\C$ in the variables $z_1,\dots,z_n$, of size $s$ in the form above, with $p$ sums and differences and scalar leaves of absolute value at most $2^b$, $b\ge 0$, and put $\Pi=2^{p+b(s+1)}$.
Let $\widetilde C$ be the syntactically set-multilinear circuit on the groups $\{y_i,x_i\}$ given by the construction of \cref{src:16.9}, in its coefficient version or in its evaluation version, and let $\sum_\beta g_\beta h_\beta$ be the expression of its output as a sum of balanced products given by \cref{src:16.6}.
Then every entry of every table $g_\beta$ has absolute value at most $2^n\Pi$, and every entry of every table $h_\beta$ has absolute value at most $4^n\Pi^2$.
In the coefficient version the factors $2^n$ and $4^n$ can be omitted.
\end{lemma}

\begin{proof}
We recall the shape of $\widetilde C$ from the proof of \cref{src:16.9}.
For every gate $v$ of $C$, with support $A_v$ and $f_v=\sum_{T\subseteq A_v}c_{v,T}z^T$, it has a gate $F_v$ that computes a polynomial of full type on the groups in $A_v$.
In the coefficient version the coefficient of $\prod_{i\in T}x_i\prod_{i\in A_v\setminus T}y_i$ in $F_v$ is $c_{v,T}$.
In the evaluation version the coefficient of $\prod_{i\in W}x_i\prod_{i\in A_v\setminus W}y_i$ is $\sum_{T\subseteq W}c_{v,T}$, which is the value of $f_v$ at the point with ones at the positions in $W$ and zeros elsewhere.
A variable leaf $z_i$ becomes $x_i$, a scalar leaf keeps its number, and a product $F_v=F_uF_w$ is a product gate.
A sum or difference $F_v$ is formed from its two inputs after each has been multiplied by padding factors for the groups of $A_v$ that it lacks: $y_i$ in the coefficient version and $x_i+y_i$ in the evaluation version.
The output is padded in the same way to full type.
The other gates of $\widetilde C$ are the gates of these padding products, and the only new sums are the gates $x_i+y_i$.

Step 1: the gates of $\widetilde C$.
In the coefficient version $\norm{F_v}_1=\norm{f_v}_1$.
In the evaluation version $F_v$ has $2^{\abs{A_v}}$ coefficients, each a value of $f_v$ at a point of the Boolean cube and therefore at most $\norm{f_v}_1$ in absolute value, so $\norm{F_v}_1\le 2^{\abs{A_v}}\norm{f_v}_1$.
Multiplying by $y_i$ does not change the norm of a polynomial, and multiplying by $x_i+y_i$ a polynomial that does not involve the group $i$ doubles it.
The padding groups of a gate are disjoint from the support of the polynomial that is padded.
So every gate of $\widetilde C$ computes either a product of at most $n$ padding factors, of norm at most $2^n$, or such a product times some $F_v$, of norm at most $2^n\norm{f_v}_1$.
By \cref{app:PK:lem2}(iii) every gate of $\widetilde C$ has norm at most $2^n\Pi$, and at most $\Pi$ in the coefficient version.
The table $g_\beta$ is the coefficient table of a gate of $\widetilde C$, namely an input of the frontier gate $\beta$, so its entries are bounded as claimed.

Step 2: parse trees of $\widetilde C$.
The circuit $\widetilde C$ is again in the form above: the gate $F_v$ has a variable below it whenever $v$ is not a leaf, and the padding gates have one.
It is syntactically multilinear, because the two inputs of a product gate have disjoint types and therefore disjoint sets of variables.
In a parse tree of a gate of type $T$ of a syntactically set-multilinear circuit, the variables at the leaves are exactly one variable from each group of $T$, by induction on the depth: sums combine equal types and products join disjoint types.
Let $\widetilde P$ be a parse tree of the output gate of $\widetilde C$.
The gates $F_v$ are connected in $\widetilde C$ as the gates $v$ are in $C$, except that padding products are inserted between a sum or difference and its inputs, and above the output.
So the vertices of $\widetilde P$ labelled by gates $F_v$ form a parse tree of the output gate of $C$, with the same choices at the sums and differences.
Moreover $\widetilde P$ is determined by this parse tree of $C$ and by its choices at the padding sums $x_i+y_i$.
These padding sums contribute variables of pairwise different groups, so at most $n$ of them occur in $\widetilde P$.
Hence the output gate of $\widetilde C$ has at most $2^p\cdot 2^n$ parse trees, and at most $2^p$ in the coefficient version, where there are no padding sums.
The scalar leaves of $\widetilde P$ are those of the parse tree of $C$, so there are at most $s+1$ of them by \cref{app:PK:lem2}(ii).

Step 3: the cofactors.
We recall \cref{src:16.6} for $\widetilde C$, whose output has full type $[n]$.
A gate is heavy if its type has more than $2n/3$ groups, and a frontier gate $\beta$ is a heavy product gate whose two inputs are not heavy.
Then $h_\beta=j_\beta Q_\beta$, where $j_\beta$ is the input of $\beta$ that is not $g_\beta$ and $Q_\beta$ is the cofactor of $\beta$.
Let $\widetilde C_Y$ be the circuit obtained from $\widetilde C$ by replacing each frontier gate $\beta$ by a leaf that carries a new indeterminate $Y_\beta$.
The type of a gate contains the types of all gates below it, so no gate below a gate that is not heavy is heavy, and in particular none is a frontier gate.
By induction on the depth, every parse tree in $\widetilde C_Y$ of a heavy gate has exactly one leaf with an indeterminate, and every parse tree of a gate that is not heavy has none.
Indeed, a frontier gate is now such a leaf, a heavy sum has two heavy inputs, and a heavy product that is not a frontier gate has one heavy input and one that is not heavy.
By \cref{app:PK:lem2}(i) the output of $\widetilde C_Y$ is $\sum_\beta Y_\beta Q'_\beta$, where $Q'_\beta$ is the sum, over the parse trees of the output gate of $\widetilde C_Y$ that contain the leaf $Y_\beta$, of their values divided by $Y_\beta$.
The cofactor $Q_\beta$ of \cref{src:16.6} is the coefficient of $Y_\beta$ in the same polynomial, which is linear in the indeterminates, so $Q_\beta=Q'_\beta$.

Fix a parse tree $P_\beta$ of the gate $\beta$ in $\widetilde C$.
Replacing the leaf $Y_\beta$ by $P_\beta$ turns each parse tree counted in $Q'_\beta$ into a parse tree of the output gate of $\widetilde C$.
This map is one to one, because by \cref{app:PK:lem2}(ii), applied to $\widetilde C$, the gate $\beta$ labels only one vertex of the image, and cutting off the subtree at that vertex gives back the original parse tree.
So the sum $Q'_\beta$ has at most $2^p2^n$ terms, and at most $2^p$ in the coefficient version.
Each term is a monomial with a sign, times the product of the scalar leaves of the parse tree, which are among those of its image, so there are at most $s+1$ of them by Step 2.
Each term therefore has a coefficient of absolute value at most $2^{b(s+1)}$, and $\norm{Q_\beta}_1\le 2^n\Pi$, resp.\ $\Pi$.
By Step 1 and $\norm{h_\beta}_1\le\norm{j_\beta}_1\norm{Q_\beta}_1$ we get $\norm{h_\beta}_1\le 4^n\Pi^2$, resp.\ $\Pi^2$.
The entries of the table $h_\beta$ are coefficients of $h_\beta$, which proves the lemma.
\end{proof}

We now apply \cref{src:18.2} in the setting of \cref{src:16.10}, where $\nu=n$ and $Q_n$ is the system of \cref{src:16.5:def1}.
The circuit need not compute a Boolean zero exactly; it suffices that its table approximates one within the error that \cref{src:18.2} tolerates.

\begin{theorem}\label{app:PK:circuits}
Let $\eta=\gamma'/84$ be as in \cref{src:18.2}.
For every $\delta>0$ there are infinitely many $n$ with the following property.
Let $C$ be a syntactically multilinear circuit over $\C$ in the variables $z_1,\dots,z_n$, of size $s$ in the form above, whose scalar leaves have absolute value at most $2^b$, with $b\ge 0$.
If the coefficient table of the polynomial computed by $C$, or its table of values on $\{0,1\}^n$, differs from a Boolean zero of $Q_n$ by at most $2^{-3n}$ in every entry, then
\[
(b+1)s^5>2^{(\eta-\delta)n}.
\]
In particular $s>2^{(\eta/5-\delta)n}$ whenever $b\le 2^{\delta n}$.
\end{theorem}

\begin{proof}
Let $\delta>0$, and let $n$ be one of the infinitely many lengths given by \cref{src:18.2} for the slack $\delta/2$, large enough for the inequalities below.
Let $C$ be as in the statement, and let $w$ be the Boolean zero of $Q_n$ that its table approximates.
The construction of \cref{src:16.9} gives a syntactically set-multilinear circuit $\widetilde C$ on the $n$ groups $\{y_i,x_i\}$ with $S\le c_0ns$ gates, for an absolute constant $c_0$, whose output table is the coefficient table, or the table of values, of the polynomial computed by $C$.
By \cref{src:16.6} this table is a sum of at most $S$ products $g_\beta h_\beta$ of complex tables across splits of the $n$ groups with between $n/3$ and $2n/3$ groups on each side.
Both constructions use only additions, subtractions and multiplications, so they apply over $\C$.
By \cref{app:PK:lem3} every entry of every factor table has absolute value at most $4^n\Pi^2=2^{2n+2p+2b(s+1)}\le 2^\lambda$ with
\[
\lambda=2n+2(b+1)(s+1)\ \ge 1 ,
\]
since $p\le s$.
The sum approximates $w$ within $2^{-3n}$ in every entry.
\Cref{src:18.2}, in its form for complex products, gives $(2S)^4(\lambda+1)>2^{(\eta-\delta/2)n}$.
Since $n,s\ge 1$ and $b\ge 0$ we have $\lambda+1\le 7n(b+1)s$, and therefore
\[
112\,c_0^4\,n^5\,(b+1)s^5\ \ge\ (2S)^4(\lambda+1)\ >\ 2^{(\eta-\delta/2)n}.
\]
For large $n$ this gives $(b+1)s^5>2^{(\eta-\delta)n}$.
If moreover $b\le 2^{\delta n}$, then $(b+1)\le 2^{\delta n+1}$, so $s^5>2^{(\eta-2\delta)n-1}$, and $s>2^{(\eta/5-\delta)n}$ after the slack is adjusted.
\end{proof}

The bound charges the magnitude of the scalar leaves and nothing else.
The scalars need not have any short exact description, and the circuit may share gates and have any depth.
What the proof uses of syntactic multilinearity is the count of parse trees in \cref{app:PK:lem2}; for circuits of unrestricted topology this count fails, and \cref{app:PK:variants} charges the constant terms of the gates instead.

\subsection{Unrestricted topology, branching programs and border circuits}\label{app:PK:variants}

\Cref{src:18.1:rem2} names three further models to which the verification of \cref{src:18.2} applies.
For a circuit of unrestricted topology the count of parse trees of \cref{app:PK:lem2} fails, since a gate may occur many times in one parse tree.
We charge instead the magnitudes of the constant terms $f_v(0)$ at all gates, as the integer height of \cref{sec:src:16.4} and the rational height of \cref{src:17.2:def1} do, and we follow the cofactors of \cref{src:16.6} along paths of the circuit.
For branching programs the paths of the program take the place of parse trees.
For border circuits we specialize the parameter to a small number and apply \cref{app:PK:circuits}.
Throughout, $\eta=\gamma'/84$ as in \cref{src:18.2}, and $\delta(v)$ is the depth of a gate $v$, with leaves at depth zero.

For a circuit $C$ over $\C$, in any form, the archimedean scalar height is
\[
h_\infty(C)=\max_v\ceil{\log_2\bigl(1+\abs{f_v(0)}\bigr)} ,
\]
where the maximum is over all gates $v$ of $C$, leaves included.
So $h_\infty(C)\le b$ says that every gate has a constant term of absolute value below $2^b$.

\begin{lemma}\label{app:PK:lem4}
Let $C$ be a circuit over $\C$ with $h_\infty(C)\le b$.
Then the homogeneous part of degree $j$ of the polynomial at a gate $v$ satisfies
\[
\norm{(f_v)_j}_1\le 2^{\,b+(b+1)\delta(v)j}\qquad(j\ge 0).
\]
\end{lemma}

\begin{proof}
The proof of \cref{src:16.8} applies without change.
It uses that $\abs{f_v(0)}<2^b$ at every gate, which follows from $h_\infty(C)\le b$; that a variable has a part of degree one of norm one and a scalar leaf has no part of positive degree; and that the norm $\norm{\cdot}_1$ of a sum or a product of two polynomials is at most the sum or the product of their norms.
None of these steps uses integrality.
\end{proof}

The next lemma is the analogue of \cref{app:PK:lem3} for the extraction of the component of full type.
We recall the circuit of \cref{src:5.13} for a circuit $G$ in $d$ groups of variables.
For every gate $v$ of $G$ and every $I\subseteq[d]$ it has a gate $(v,I)$ that computes the component $(f_v)_I$, the sum of the terms of $f_v$ whose monomials have degree one in each group of $I$ and degree zero in the other groups.
If $v$ is a sum or difference of $u$ and $w$, then $(v,I)$ is the sum or difference of $(u,I)$ and $(w,I)$.
If $v$ is the product of $u$ and $w$, then $(v,I)$ is obtained by adding, one after another, the products $(u,J)\times(w,I\setminus J)$ over $J\subseteq I$.
At the leaves the component of type $\{i\}$ of a variable of group $i$ is the variable, the component of empty type of a scalar leaf is its number, and all other components are zero.

\begin{lemma}\label{app:PK:lem5}
Let $G$ be a circuit over $\C$ with $s$ gates in $d\ge 2$ groups of variables, with $h_\infty(G)\le b$ and $b\ge 0$.
Let $G'$ be the syntactically set-multilinear circuit of \cref{src:5.13} that computes the components $(f_v)_I$, and let $\sum_\beta g_\beta h_\beta$ be the expression given by \cref{src:16.6} for the gate of $G'$ that computes the component of full type of the output of $G$.
Then every entry of every table $g_\beta$ and $h_\beta$ has absolute value at most $2^{4(b+1)s(d+1)}$.
\end{lemma}

The tables $g_\beta$ and the factors $j_\beta$ with $h_\beta=j_\beta Q_\beta$ are components of gates of $G$ and are bounded by \cref{app:PK:lem4}.
The cofactor $Q_\beta$ is a sum over paths from $\beta$ to the output.
Such a path is a path of $G$ together with the groups that the path collects on the way, and its weight is a product of components of total degree at most $d$.
This is why the bound is exponential in $(b+1)sd$ and not in the formal degree.

\begin{proof}
Step 1: components.
The component $(f_v)_I$ consists of some of the terms of the homogeneous part of degree $\abs{I}$ of $f_v$.
Since $\delta(v)<s$, \cref{app:PK:lem4} gives $\norm{(f_v)_I}_1\le 2^{b+(b+1)s\abs{I}}\le 2^{b+(b+1)sd}$.

Step 2: the frontier gates.
The product gates of $G'$ are the gates $(u,J)\times(w,K)$ with disjoint $J$ and $K$.
As in \cref{src:16.6} a gate of $G'$ is heavy if its type has more than $2d/3$ groups, and a frontier gate $\beta$ is a product gate $(u,J)\times(w,K)$ with $\abs{J},\abs{K}\le 2d/3<\abs{J\cup K}$.
Its two inputs are components, one of them is $g_\beta$ and the other is $j_\beta$, and $h_\beta=j_\beta Q_\beta$, where $Q_\beta$ is the cofactor of $\beta$.
By Step 1, $g_\beta$ and $j_\beta$ have norm at most $2^{b+(b+1)sd}$.

Step 3: the cofactor as a sum over paths.
The cofactor is computed in \cref{src:16.6} by a pass through the heavy gates: it starts with one at $\beta$ and zero at the other frontier gates, adds or subtracts at sums, and multiplies at a heavy product that is not a frontier gate by its input that is not heavy.
Unfolding this recursion, $Q_\beta$ is the sum, over the directed paths from $\beta$ to the output gate of $G'$ through heavy gates, of the product of the inputs that are not heavy at the product gates of the path, with a sign.
Here a path is a sequence of gates in which each gate is an input of the next, and a gate that is used twice as an input of the same gate gives two paths.

Step 4: counting the paths.
Let $\beta=(u,J)\times(w,K)$ be added into the component $(v_0,I_0)$, where $v_0$ is the product of $u$ and $w$ and $I_0=J\cup K$.
A path from $\beta$ to the output passes through a sequence of components $(v_0,I_0),(v_1,I_1),\dots,(v_\ell,I_\ell)$ with $v_\ell$ the output gate of $G$ and $I_\ell=[d]$.
Between two consecutive components it passes either through the sum or difference $(v_{i+1},I_i)$ of $(v_i,I_i)$ and another component, so that $I_{i+1}=I_i$, or through a product gate $(v_i,I_i)\times(w_i,K_i)$, or $(w_i,K_i)\times(v_i,I_i)$, followed by the additions into $(v_{i+1},I_i\cup K_i)$.
In the second case the input $(w_i,K_i)$ is the one that is not heavy, and the part of the path through the additions is determined by the product gate, because the additions into one component are performed one after another.
So the path is determined by the path $v_0,v_1,\dots,v_\ell$ of $G$, together with the input of $v_{i+1}$ used at each step, and by the sets $K_i$ at the products.
A path of $G$ visits each gate at most once, so there are at most $2^s$ choices for its set of gates and at most $2^s$ choices for the inputs used, hence at most $4^s$ paths from $v_0$ to the output.
The types increase from $I_0$ to $[d]$, and the type $K_i$ of the input that is not heavy is disjoint from the type of the heavy one.
So the sets $K_i$ are pairwise disjoint with union $[d]\setminus I_0$, and they are determined by assigning each group of $[d]\setminus I_0$ to one of the at most $s$ product steps.
This gives at most $s^d$ choices, and at most $4^ss^d$ paths from $\beta$.

Step 5: the bound.
A path has at most $s$ product steps, and the inputs that are not heavy along it are components $(f_{w_i})_{K_i}$ with $\sum_i\abs{K_i}\le d$.
By Step 1 their product has norm at most $2^{bs+(b+1)sd}$.
Hence $\norm{Q_\beta}_1\le 4^ss^d\,2^{bs+(b+1)sd}$, and with Step 2
\[
\norm{h_\beta}_1\le\norm{j_\beta}_1\norm{Q_\beta}_1\le 2^{\,b+2s+d\log_2s+bs+2(b+1)sd}.
\]
Since $s\ge 1$ and $b\ge 0$, we have $b+2s+bs\le 3(b+1)s$ and $d\log_2s\le ds\le(b+1)sd$, so the exponent is at most $3(b+1)s+3(b+1)sd\le 4(b+1)s(d+1)$.
The tables $g_\beta$ are bounded by Step 2, and the entries of a table are at most its norm.
\end{proof}

The first variant is the analogue of \cref{src:16.12} with complex constants charged by magnitude.
As there, $d\ge 2$ is fixed, $m=2^n$, and $P_{d,n}$ is the polynomial of \cref{src:16.12}, built from the witness family with $\nu=dn$.

\begin{theorem}\label{app:PK:thm1}
For every $\delta>0$ and infinitely many $n$, every circuit $C$ over $\C$ of size $s$ that computes $P_{d,n}$ and has $h_\infty(C)\le b$ satisfies
\[
81^d\,(b+1)s^5>m^{(\eta-\delta)d}.
\]
In particular $\max(s,h_\infty(C))>m^{(\eta/6-\delta)d}$.
No restriction is placed on the topology, the depth or the formal degree of the circuit.
\end{theorem}

\begin{proof}
Let $n$ be one of the lengths given by \cref{src:18.2} on $d$ slots of size $2^n$ for the slack $\delta/2$, large enough for the inequalities below.
At such a length the table $D^{(d)}_n$ is a Boolean zero of $Q_n$.
Let $C$ compute $P_{d,n}$, with $h_\infty(C)\le b$, and let $G'$ be the circuit of \cref{src:5.13} for $C$, with at most $c_13^ds$ gates for a constant $c_1$.
Its gate for the component of full type of the output computes $P_{d,n}$ itself, since $P_{d,n}$ has full type, and its coefficient table is $D^{(d)}_n$.
By \cref{src:16.6} this table is a sum of at most $c_13^ds$ products of complex tables across splits of the $d$ slots with between $d/3$ and $2d/3$ slots on each side.
By \cref{app:PK:lem5} their entries have absolute value at most $2^\lambda$ with $\lambda=4(b+1)s(d+1)\ge 1$.
\Cref{src:18.2} on $d$ slots, in its form for complex products, gives
\[
(2c_13^ds)^4\,(4(b+1)s(d+1)+1)>2^{(\eta-\delta/2)dn}=m^{(\eta-\delta/2)d}.
\]
The left side is at most $80\,c_1^4(d+1)\,81^d(b+1)s^5$.
Since $d$ is fixed, this gives $81^d(b+1)s^5>m^{(\eta-\delta)d}$ for large $n$.
For the last assertion take $b=h_\infty(C)$ and use $(b+1)s^5\le 2\max(b,s)^6$, which holds when $\max(b,s)\ge 1$; the factors $2\cdot 81^d$ are absorbed by adjusting the slack.
\end{proof}

The second variant concerns algebraic branching programs over $\C$, defined as the integer programs before \cref{src:16.14} but with affine labels whose coefficients are complex numbers.
We keep the notation of \cref{src:16.14}: $v$ vertices, longest path of length $\ell$, at most one labelled edge for each ordered pair of vertices, and $t=dm$ variables.

\begin{theorem}\label{app:PK:thm2}
Let $4\mid d$.
For every $\delta>0$ and infinitely many $n$, every algebraic branching program over $\C$ that computes $P_{d,n}$, with $v$ vertices, longest path length $\ell$, and affine labels whose coefficients have absolute value at most $2^b$, $b\ge 0$, satisfies
\[
v^4\,\ell\,\bigl(b+1+\log_2(v(t+1))\bigr)\,16^d>m^{(\eta-\delta)d}.
\]
In particular $v>m^{(\eta/5-\delta)d}$ whenever $\ell\le v$ and $b\le m^{\delta d}$.
\end{theorem}

\begin{proof}
Let $n$ be as in the proof of \cref{app:PK:thm1}.
The degree cut in the proof of \cref{src:16.14} uses only additions and multiplications, so it applies over $\C$.
It writes the part of full type of the homogeneous part of degree $d$ of the computed polynomial, which is $P_{d,n}$, as
\[
\sum_{w}\ \sum_{I\subseteq[d],\ \abs{I}=d/2}(a_w)_I\,(b_w)_{I^c},
\]
where $w$ runs over the vertices, $a_w$ is the sum over the prefixes of paths that end at $w$ with their $(d/2)$-th linear edge, and $b_w$ is the sum over the suffixes from $w$ of degree $d/2$.
These are at most $v\,2^d$ products of complex tables across splits of the $d$ slots with exactly $d/2$ slots on each side.

Each label is an affine form in $t$ variables with $t+1$ coefficients of absolute value at most $2^b$, so its norm is at most $(t+1)2^b$, and the norm of its constant part and of its linear part is at most the same.
A prefix of a path has at most $\ell$ edges, and its contribution to $a_w$ is a product of parts of their labels, of norm at most $((t+1)2^b)^\ell$.
There are at most $(\ell+1)v^\ell$ paths of length at most $\ell$ from the source, so $\norm{a_w}_1\le(\ell+1)v^\ell((t+1)2^b)^\ell$, and the same bound holds for $b_w$.
The entries of the tables $(a_w)_I$ and $(b_w)_{I^c}$ are coefficients of $a_w$ and $b_w$, so they have absolute value at most $2^\lambda$ with
\[
\lambda=\log_2(\ell+1)+\ell\bigl(b+\log_2(v(t+1))\bigr)\le\ell\bigl(b+1+\log_2(v(t+1))\bigr),
\]
and $\lambda\ge 1$ may be assumed.
\Cref{src:18.2} on $d$ slots, for complex products and with the error zero, gives $(2v2^d)^4(\lambda+1)>m^{(\eta-\delta/2)d}$.
Since $\lambda+1\le 2\ell(b+1+\log_2(v(t+1)))$, the left side is at most $32\,v^4\,\ell\,(b+1+\log_2(v(t+1)))\,16^d$, and for large $n$ the constant $32$ is absorbed by the slack.

For the last assertion we may assume $v\le m^d$, since otherwise there is nothing to prove.
Then $\log_2(v(t+1))\le dn+\log_2(dm+1)\le 3dn$, and with $\ell\le v$ and $b\le m^{\delta d}$ the inequality gives $v^5\,(m^{\delta d}+1+3dn)\,16^d>m^{(\eta-\delta)d}$.
For large $n$ this gives $v>m^{(\eta/5-\delta')d}$ with a slack $\delta'$ that tends to zero with $\delta$.
\end{proof}

The third variant concerns border computations.
The scalar leaves of the circuit are Laurent polynomials in a parameter $\varepsilon$, the circuit computes a table whose entries are Laurent polynomials in $\varepsilon$, and the table tends to a Boolean zero as $\varepsilon\to0$.
We specialize $\varepsilon$ to a value so small that the table is within the error of \cref{src:18.2}, and charge the growth of the leaves.
The pole order $q$ of the leaves enters linearly, and the approximation order is not charged at all.

\begin{theorem}\label{app:PK:thm3}
For every $\delta>0$ and infinitely many $n$ the following holds.
Let $C_\varepsilon$ be a syntactically multilinear circuit in the variables $z_1,\dots,z_n$, with $s$ gates in the form of \cref{sec:app:PK:circuits}, whose scalar leaves carry Laurent polynomials $\sum_{j=-q}^{q'}a_j\varepsilon^j$ with complex coefficients $\abs{a_j}\le 2^b$, where $b\ge 0$ and $q,q'\ge 0$ are integers.
Suppose that the coefficient table of the polynomial computed by $C_\varepsilon$, or its table of values on $\{0,1\}^n$, has the form $w+\varepsilon R_\varepsilon$, where $w$ is a Boolean zero of $Q_n$ and $R_\varepsilon$ is a table of polynomials in $\varepsilon$.
Then
\[
(q+1)\bigl(b+\log_2(q+q'+2)+n\bigr)\,s^6>2^{(\eta-\delta)n}.
\]
\end{theorem}

\begin{proof}
Let $n$ be one of the lengths given by \cref{app:PK:circuits} for the slack $\delta/2$, large enough for the inequality at the end.
Write the table of $C_\varepsilon$ as $T(\varepsilon)=\sum_jT_j\varepsilon^j$ with tables $T_j$.
By hypothesis $T_j=0$ for $j<0$ and $T_0=w$.

By \cref{app:PK:lem2}(i), over the ring of Laurent polynomials, the polynomial computed by $C_\varepsilon$ is the sum of the values of the parse trees of its output gate, and by \cref{app:PK:lem2}(ii) there are at most $2^p\le 2^s$ of them, each with at most $s+1$ scalar leaves.
A leaf carries a Laurent polynomial whose coefficients have absolute values summing to at most $(q+q'+1)2^b$, which is at least one.
So the coefficients, in $\varepsilon$, of the value of a parse tree have absolute values summing to at most $((q+q'+1)2^b)^{s+1}$.
An entry of $T(\varepsilon)$ is a coefficient of the computed polynomial or its value at a point of $\{0,1\}^n$, and in both cases it is obtained from the values of the parse trees by taking coefficients of monomials or by setting each variable to zero or one.
Hence for every entry $u$
\[
\sum_j\abs{T_j(u)}\le 2^{L_1},\qquad L_1=s+(s+1)\bigl(b+\log_2(q+q'+1)\bigr).
\]

Put $\varepsilon_0=2^{-L_1-3n}$, which lies in $(0,1)$.
Specializing $\varepsilon=\varepsilon_0$ turns $C_\varepsilon$ into a syntactically multilinear circuit $C_{\varepsilon_0}$ over $\C$ with the same $s$ gates, whose table is $T(\varepsilon_0)$.
For every entry $u$,
\[
\abs{T(\varepsilon_0)(u)-w(u)}=\Bigl\lvert\sum_{j\ge 1}T_j(u)\varepsilon_0^j\Bigr\rvert\le\varepsilon_0\sum_j\abs{T_j(u)}\le 2^{-3n}.
\]
A scalar leaf of $C_{\varepsilon_0}$ has absolute value at most $\sum_j\abs{a_j}\varepsilon_0^{j}\le(q+q'+1)2^b\varepsilon_0^{-q}=2^{b'}$ with
\[
b'=b+\log_2(q+q'+1)+q(L_1+3n).
\]
\Cref{app:PK:circuits} gives $(b'+1)s^5>2^{(\eta-\delta/2)n}$.

It remains to bound $b'$.
Put $B=b+\log_2(q+q'+2)$, so that $B\ge 1$ and $b+\log_2(q+q'+1)\le B$.
Then $L_1\le s+(s+1)B\le 3sB$, and
\[
b'+1\le B+1+q(3sB+3n)\le 2B+3qs(B+n)\le 3(q+1)s(B+n).
\]
Hence $3(q+1)(B+n)s^6>2^{(\eta-\delta/2)n}$, and the factor $3$ is absorbed by the slack for large $n$.
\end{proof}

\begin{remark}\label{app:PK:rem5}
The three variants use \cref{src:18.2} with the exponent $\eta=\gamma'/84$ proved in the main text.
Under the hypotheses of \cref{app:PK:exponents}, which rest on the missing certificate of \cref{app:PK:gap1}, their proofs give larger exponents in the same way.
With the threshold $1/15$, \cref{app:PK:circuits,app:PK:thm1,app:PK:thm3} hold with $\gamma'/15$ in place of $\eta$.
\Cref{app:PK:thm2} uses only splits with exactly $d/2$ slots on each side, and with the threshold $1/8$ it holds with $\gamma'/8$ in place of $\eta$, which gives $v>m^{(\gamma'/40-\delta)d}$ under the same conditions on $\ell$ and $b$.
These statements are conditional, and nothing in this paper depends on them.
\end{remark}

\subsection{Slab estimates for two and three cuts}\label{app:PK:slabs}

\Cref{src:18.3} removes a huge summand of low rank across one cut by moving a skeleton of the other summand into it, and \cref{src:18.4} applies this to two crossing cuts.
The skeleton is bilinear in the other summand, and this is why the rank across the second cut grows to $r'+r^2(r')^2$.
This subsection proves estimates in which the price is linear in the eliminated rank.
The correction is a projection of the other summand by operators on single cells, and its rank is controlled by counting the large singular values of slabs, the matrices obtained by contracting a summand with a vector in one cell.
\Cref{sec:app:PK:two} treats two crossing cuts.
\Cref{sec:app:PK:toy,sec:app:PK:three} treat the three pairings of four cells, where the count of large singular values needs the hypothesis that the two other summands have positive rank.
\Cref{sec:app:PK:star} treats the star on five cells, where only an exact count of ranks and some special counts are proved.
All results of this subsection are statements of linear algebra, and none of them is used for a lower bound in this paper.

\subsubsection{Notation and facts about singular values}\label{sec:app:PK:slabnotation}

We work on four cells numbered $1$ to $4$, as in \cref{src:18.4}.
For two crossing cuts $(A_1\mid B_1)$ and $(A_2\mid B_2)$ of any set of coordinates the cells are $A_1\cap A_2$, $A_1\cap B_2$, $B_1\cap A_2$ and $B_1\cap B_2$, so that the two cuts become $12\mid 34$ and $13\mid 24$.
Cell $c$ carries the space $V_c=\C^{N_c}$, or $\R^{N_c}$, with the standard inner product $\langle\cdot,\cdot\rangle$, linear in its second argument, and $N=N_1N_2N_3N_4$.
A tensor is a table on the four cells, and $\norm{T}_2$ is its Euclidean norm, as in \cref{sec:src:18.2}.
A table $x$ on two cells, say on the cells $1$ and $3$, is also read as the matrix with rows indexed by cell $1$ and columns by cell $3$, that is, as a linear map $V_3\to V_1$.
For a subspace $A$ we write $P_A$ for the orthogonal projection onto $A$.
Operators on single cells act on tensors in the obvious way; for instance $(P_A\otimes P_B\otimes 1\otimes 1)T$ is the tensor whose matrix across $12\mid 34$ is $(P_A\otimes P_B)M(T)$, in the notation of the next definition.

\begin{definition}\label{app:PK:def5}
Let $T$ be a tensor on the four cells.
\begin{enumerate}[label=(\roman*)]
\item $M(T)$ is the matrix of $T$ across $12\mid 34$, read as a linear map $V_3\otimes V_4\to V_1\otimes V_2$.
We put $\norm{T}_{\mathrm{op}}=\sigma_1(M(T))$ and, for $\theta>0$, $r^T(\theta)=\#\{i:\sigma_i(M(T))>\theta\}$.
\item For $\varphi\in V_1$ the slab of $T$ at $\varphi$ is the linear map $S^T_\varphi=(\varphi^*\otimes 1)M(T)\colon V_3\otimes V_4\to V_2$, where $\varphi^*$ is the linear form $\langle\varphi,\cdot\rangle$ on $V_1$.
It is the matrix of the contraction of $T$ with $\varphi$ in the first cell, with rows indexed by cell $2$.
For $\theta>0$ we put $g^T_\theta(\varphi)=\#\{i:\sigma_i(S^T_\varphi)>\theta\}$.
\item The slab count at $\theta$ of an orthonormal basis $(\varphi_a)$ of $V_1$ is $\sum_ag^T_\theta(\varphi_a)$.
\end{enumerate}
\end{definition}

For a product $x(u_1,u_3)\,y(u_2,u_4)$ we have $M(x\otimes y)(\gamma\otimes\delta)=x\gamma\otimes y\delta$, and its slab at $\varphi$ is $\gamma\otimes\delta\mapsto\langle\varphi,x\gamma\rangle\,y\delta$.
For a unit vector $\varphi$ the map $\varphi^*\otimes 1$ has norm one, so
\begin{equation}\label{eq:PK:slabdom}
\sigma_i(S^T_\varphi)\le\sigma_i(M(T))\quad\text{for all }i,\qquad g^T_\theta(\varphi)\le r^T(\theta).
\end{equation}
We use the following standard facts about singular values.

\begin{lemma}\label{app:PK:lem6}
Let $A$, $B$ and $E$ be matrices of the same size and $s,t,\theta\ge 0$.
\begin{enumerate}[label=(\roman*)]
\item $\#\{i:\sigma_i(A+B)>s+t\}\le\#\{i:\sigma_i(A)>s\}+\#\{i:\sigma_i(B)>t\}$, and $\#\{i:\sigma_i(A+E)>t\}\ge\#\{i:\sigma_i(A)>t\}-\rank E$.
\item $\sigma_i(XAY)\le\norm{X}_{\mathrm{op}}\norm{Y}_{\mathrm{op}}\sigma_i(A)$ for all $i$ and all matrices $X,Y$ of fitting sizes. In particular passing to a submatrix, to the restriction to a subspace, or to a compression does not increase any $\sigma_i$.
\item If $W$ is a subspace of codimension $c$ of the domain of $A$, then $\#\{i:\sigma_i(A|_W)>t\}\ge\#\{i:\sigma_i(A)>t\}-c$.
\item $\norm{A}_2\le\sqrt{\rank A}\,\norm{A}_{\mathrm{op}}$; if $A$ has no singular value above $\theta$, then $\norm{A}_2\le\theta\sqrt{\rank A}$.
\item If the domain of $A$ is an orthogonal sum $W_1\oplus\dots\oplus W_q$, then $\norm{A}_{\mathrm{op}}^2\le\sum_j\norm{A|_{W_j}}_{\mathrm{op}}^2$ and $\#\{i:\sigma_i(A)>\theta\}\le\sum_j\#\{i:\sigma_i(A|_{W_j})>\theta/\sqrt q\}$.
\item Let $Z_1,\dots,Z_q$ be vectors that span a space of dimension $\rho\ge 1$, and choose $\rho$ of them for which the determinant of their coordinates in a fixed basis of that space has the largest absolute value. Then every $Z_j$ is a combination of the chosen vectors with coefficients of absolute value at most one.
\end{enumerate}
\end{lemma}

\begin{proof}
(i) The inequality $\sigma_{i+j-1}(A+B)\le\sigma_i(A)+\sigma_j(B)$ of Weyl, applied with $i$ and $j$ one more than the two counts on the right, gives the first claim.
The second follows from the first applied to $A=(A+E)+(-E)$ with the thresholds $t$ and $0$, since $-E$ has $\rank E$ nonzero singular values.
(ii) is the variational characterization of singular values.
(iii) We have $A=AP_W+AP_{W^\perp}$, and $AP_{W^\perp}$ has rank at most $c$, so (i) gives $\#\{\sigma_i(AP_W)>t\}\ge\#\{\sigma_i(A)>t\}-c$; and $AP_W$ has the same nonzero singular values as $A|_W$.
(iv) $\norm{A}_2^2=\sum_i\sigma_i(A)^2$, a sum of at most $\rank A$ terms.
(v) With the restrictions $A_j=A|_{W_j}$ we have $AA^*=\sum_jA_jA_j^*$, a sum of positive semidefinite matrices.
The first claim follows since the largest eigenvalue is subadditive.
For the second, let $c_j=\#\{\sigma_i(A_j)>\theta/\sqrt q\}$.
The inequality of Weyl for sums of Hermitian matrices, $\lambda_{i_1+\dots+i_q-q+1}(\sum_jB_j)\le\sum_j\lambda_{i_j}(B_j)$, with $i_j=c_j+1$ gives $\lambda_{c_1+\dots+c_q+1}(AA^*)\le q\cdot\theta^2/q=\theta^2$.
(vi) is the rule of Cramer: the coefficient of the $l$-th chosen vector in $Z_j$ is a quotient of two such determinants, and the denominator has the largest absolute value.
\end{proof}

\subsubsection{Two crossing cuts}\label{sec:app:PK:two}

Let $w=F_1+F_2$ with $\rank_{12\mid 34}F_1\le r$ and $\rank_{13\mid 24}F_2\le r'$.
We write
\[
K=F_2=\sum_{k\le r'}x_k\otimes y_k,
\]
with tables $x_k$ on the cells $1,3$ and $y_k$ on the cells $2,4$, and $Y=\spn\{y_k\}$, a space of linear maps $V_4\to V_2$ of dimension at most $r'$.
For $\varphi\in V_1$ and $\gamma\in V_3$ let
\[
K(\varphi,\gamma)=S^K_\varphi(\gamma\otimes\cdot)=\sum_{k\le r'}\langle\varphi,x_k\gamma\rangle\,y_k\ \in Y ,
\]
the restriction of the slab at $\varphi$ to $\gamma\otimes V_4$.
It is linear in $\gamma$ and conjugate linear in $\varphi$, which does not affect any count of dimensions below.
For an orthonormal basis $(\gamma_c)$ of $V_3$ the slab $S^K_\varphi$ is the concatenation of the blocks $K(\varphi,\gamma_c)$, and each block is a restriction of the slab.

The correction of $F_2$ will be a sum of a few terms $(P_{A_i}\otimes P_{B_i}\otimes 1\otimes 1)K$ with subspaces $A_i\subseteq V_1$ and $B_i\subseteq V_2$.
Such a term keeps the type of $K$, and its rank across $12\mid 34$ is at most $\dim A_i\dim B_i$.
The next lemma finds, for a group of orthonormal vectors of cell $1$ whose slabs have few large singular values, one small space of cell $2$ that carries the large part of all these slabs.

\begin{lemma}\label{app:PK:lem7}
Let $\varphi_1,\dots,\varphi_q$ be orthonormal vectors of $V_1$ with span $A$, let $\theta>0$, and let $g=\max_ag^K_\theta(\varphi_a)$.
There is a subspace $B\subseteq V_2$ with $\dim B\le r'g$ and
\[
\norm{(P_A\otimes(1-P_B)\otimes 1\otimes 1)K}_2\le r'\theta\sqrt{q\,N_2N_3}.
\]
\end{lemma}

\begin{proof}
Fix an orthonormal basis $(\gamma_c)$ of $V_3$.
The matrices $Z_{a,c}=K(\varphi_a,\gamma_c)$ lie in $Y$.
If they are all zero, take $B=0$.
Otherwise let $\rho\le r'$ be the dimension of their span and choose $Z_1,\dots,Z_\rho$ among them as in \cref{app:PK:lem6}(vi), so that every $Z_{a,c}$ is $\sum_jt_jZ_j$ with $\abs{t_j}\le 1$.
Let $B_j$ be the span of the left singular vectors of $Z_j$ with singular value greater than $\theta$, and $B=B_1+\dots+B_\rho$.
Each $Z_j$ is a block of the slab at some $\varphi_a$, so by \cref{app:PK:lem6}(ii) it has at most $g$ singular values greater than $\theta$, and $\dim B\le\rho g\le r'g$.
For every $a$ and $c$, using $B_j\subseteq B$,
\[
\norm{(1-P_B)Z_{a,c}}_{\mathrm{op}}\le\sum_j\norm{(1-P_B)Z_j}_{\mathrm{op}}\le\sum_j\norm{(1-P_{B_j})Z_j}_{\mathrm{op}}\le\rho\theta\le r'\theta ,
\]
and since $Z_{a,c}$ has at most $N_2$ rows, $\norm{(1-P_B)Z_{a,c}}_2\le r'\theta\sqrt{N_2}$ by \cref{app:PK:lem6}(iv).
The tensor $(P_A\otimes(1-P_B)\otimes 1\otimes 1)K$ has the orthogonal pieces $\varphi_a\otimes(1-P_B)S^K_{\varphi_a}$, and each slab is the concatenation of its blocks $Z_{a,c}$, so its squared norm is $\sum_{a,c}\norm{(1-P_B)Z_{a,c}}_2^2\le qN_3\cdot r'^2\theta^2N_2$.
\end{proof}

The slabs of the $\rho$ blocks of largest volume generate all others with coefficients at most one, so a group of slabs that each have at most $g$ large singular values has at most $r'g$ large directions in cell $2$ together.
To use the lemma we need an orthonormal basis of cell $1$ whose slab count is small.
It comes from the following chain of pivots, which is also used in \cref{sec:app:PK:three}.

\begin{lemma}\label{app:PK:lem8}
Let $\theta>0$ and write $g(\varphi)=g^K_\theta(\varphi)$.
There are an integer $p\ge 0$, subspaces $V_1=\Phi^{(1)}\supseteq\Phi^{(2)}\supseteq\dots\supseteq\Phi^{(p+1)}$, unit vectors $\varphi_s\in\Phi^{(s)}$ and pairwise orthogonal subspaces $Z_s\subseteq V_3$, for $s\le p$, with the following properties.
\begin{enumerate}[label=(\roman*)]
\item $g(\varphi_s)$ is the largest value of $g$ at unit vectors of $\Phi^{(s)}$, and $g(\varphi_s)\ge 1$; and $g$ vanishes at every unit vector of $\Phi^{(p+1)}$.
\item $\dim Z_s\le r'$ and $\dim\Phi^{(s)}-\dim\Phi^{(s+1)}\le r'^2$.
\item $K(\varphi,\gamma)=0$ whenever $\varphi\in\Phi^{(s)}$ and $\gamma\in Z_1\oplus\dots\oplus Z_{s-1}$.
\item $K(\varphi_s,\gamma)=0$ whenever $\gamma$ is orthogonal to $Z_s$. So $S^K_{\varphi_s}$ vanishes on $Z_s^\perp\otimes V_4$, and if $D_s$ is its restriction to $Z_s\otimes V_4$, then $g(\varphi_s)=\#\{i:\sigma_i(D_s)>\theta\}$.
\end{enumerate}
\end{lemma}

\begin{proof}
We construct subspaces $V_1=\Phi^{(1)}\supseteq\Phi^{(2)}\supseteq\cdots$ and $V_3=G^{(1)}\supseteq G^{(2)}\supseteq\cdots$ step by step.
At step $s$, if $g$ vanishes at every unit vector of $\Phi^{(s)}$, we stop and put $p=s-1$.
Otherwise we choose a unit vector $\varphi_s$ of $\Phi^{(s)}$ at which $g$ is largest, which exists because $g$ takes finitely many values, and we put
\begin{gather*}
G^{(s+1)}=\{\gamma\in G^{(s)}:K(\varphi_s,\gamma)=0\},\qquad Z_s=G^{(s)}\ominus G^{(s+1)},\\
\Phi^{(s+1)}=\{\varphi\in\Phi^{(s)}:K(\varphi,\gamma)=0\text{ for all }\gamma\in Z_s\},
\end{gather*}
where $G^{(s)}\ominus G^{(s+1)}$ is the orthogonal complement of $G^{(s+1)}$ in $G^{(s)}$.
The map $\gamma\mapsto K(\varphi_s,\gamma)$ takes values in $Y$, so $\dim Z_s\le r'$.
The space $\Phi^{(s+1)}$ is the kernel in $\Phi^{(s)}$ of a map into $Y^{\dim Z_s}$, so its codimension is at most $r'\dim Z_s\le r'^2$.
This gives (ii), and the $Z_s$ are pairwise orthogonal because $Z_{s'}\subseteq G^{(s')}\subseteq G^{(s+1)}$ for $s'>s$.

By construction $V_3$ is the orthogonal sum of $Z_1,\dots,Z_{s-1}$ and $G^{(s)}$.
If $\varphi\in\Phi^{(s)}$, then $\varphi\in\Phi^{(s'+1)}$ for every $s'<s$, so $K(\varphi,\cdot)$ vanishes on each $Z_{s'}$ with $s'<s$, which is (iii).
The vector $\varphi_s$ lies in $\Phi^{(s)}$, so $K(\varphi_s,\cdot)$ vanishes on $Z_1\oplus\dots\oplus Z_{s-1}$, and by the definition of $G^{(s+1)}$ it vanishes on $G^{(s+1)}$; together these spaces form $Z_s^\perp$, which is (iv).
The slab $S^K_{\varphi_s}$ is $D_s$ composed with the projection onto $Z_s\otimes V_4$, so the two have the same nonzero singular values.
If $\varphi_s$ were in $\Phi^{(s+1)}$, then $K(\varphi_s,\cdot)$ would vanish on $Z_s$ as well, and the slab at $\varphi_s$ would be zero, against $g(\varphi_s)\ge 1$.
So $\dim\Phi^{(s+1)}<\dim\Phi^{(s)}$, the construction stops after finitely many steps, and (i) holds by the stopping rule.
\end{proof}

\begin{lemma}\label{app:PK:lem9}
Let $\theta_0>0$, let $r_0=r^K(\theta_0)\ge 1$, and put $\theta=\sqrt{r_0+1}\,\theta_0$.
There is an orthonormal basis $(\varphi_a)$ of $V_1$ with
\[
\sum_ag^K_\theta(\varphi_a)\le r'^2\,r_0 .
\]
\end{lemma}

The idea is that the pivots of \cref{app:PK:lem8} have slabs supported on pairwise orthogonal pieces $Z_s\otimes V_4$ of the columns.
So the pivot slabs together form a block diagonal compression of $M(K)$, whose large singular values are bounded by those of $M(K)$.
This bounds the sum of the pivot counts by $r_0$, and every other basis vector is charged to the pivot of its step.

\begin{proof}
Take the chain of \cref{app:PK:lem8} at the threshold $\theta$, and put $\rho_s=g^K_\theta(\varphi_s)\ge 1$ for $s\le p$.
Let $p_0=\min(p,r_0+1)$.
Let $P\colon V_1\to\C^{p_0}$ be the map with the rows $\varphi_s^*$, $s\le p_0$, and let $Q$ be the inclusion of $Z_1\oplus\dots\oplus Z_{p_0}$ into $V_3$.
The block of $(P\otimes 1)M(K)(Q\otimes 1)$ that maps $Z_{s'}\otimes V_4$ to the $s$-th row block is the restriction of $S^K_{\varphi_s}$ to $Z_{s'}\otimes V_4$.
For $s'<s$ it vanishes by \cref{app:PK:lem8}(iii), for $s'>s$ it vanishes by \cref{app:PK:lem8}(iv), and for $s'=s$ it is $D_s$.
So the compression is block diagonal with the diagonal blocks $D_1,\dots,D_{p_0}$, and its singular values are those of the blocks.
The vectors $\varphi_s$ are unit vectors, so $\norm{P}_{\mathrm{op}}\le\sqrt{p_0}$, and $\norm{Q}_{\mathrm{op}}=1$.
By \cref{app:PK:lem6}(ii) and \cref{app:PK:lem8}(iv),
\[
\sum_{s\le p_0}\rho_s=\#\{i:\sigma_i((P\otimes 1)M(K)(Q\otimes 1))>\theta\}\le\#\{i:\sigma_i(M(K))>\theta/\sqrt{p_0}\}\le r_0 ,
\]
because $\theta/\sqrt{p_0}\ge\theta/\sqrt{r_0+1}=\theta_0$.
Every $\rho_s$ is at least one, so $p_0=r_0+1$ is impossible.
Hence $p\le r_0$, $p_0=p$, and $\sum_{s\le p}\rho_s\le r_0$.

Now take orthonormal bases of the spaces $\Phi^{(s)}\ominus\Phi^{(s+1)}$, $s\le p$, and of $\Phi^{(p+1)}$.
Together they form an orthonormal basis of $V_1$.
A basis vector in $\Phi^{(s)}\ominus\Phi^{(s+1)}$ is a unit vector of $\Phi^{(s)}$, so $g^K_\theta$ is at most $\rho_s$ there by \cref{app:PK:lem8}(i), and there are at most $r'^2$ such vectors by \cref{app:PK:lem8}(ii).
On $\Phi^{(p+1)}$ the function $g^K_\theta$ vanishes.
So the slab count of the basis is at most $r'^2\sum_s\rho_s\le r'^2r_0$.
\end{proof}

The maximality of the pivots is used only for the at most $r'^2$ basis vectors chosen at each step.
If one of them has a larger count than the pivot, one may restart that step with it, so the construction needs no optimization over a sphere.

\begin{theorem}\label{app:PK:thm4}
Let $w=F_1+F_2$ with $\rank_{12\mid 34}F_1\le r$, $r\ge 1$, and $\rank_{13\mid 24}F_2\le r'$, of arbitrary norms.
\begin{enumerate}[label=(\roman*)]
\item There is a representation $w=\widetilde F_1+\widetilde F_2$ with
\begin{gather*}
\rank_{12\mid 34}\widetilde F_1\le(1+2r'^3)\,r,\qquad\rank_{13\mid 24}\widetilde F_2\le r'\bigl(2+\floor{\log_2r}\bigr),\\
\norm{\widetilde F_2}_2\le r'\sqrt{(r+1)N_1N_2N_3}\;\norm{w}_{\mathrm{op}},\qquad\norm{\widetilde F_1}_2\le\norm{w}_2+\norm{\widetilde F_2}_2 .
\end{gather*}
Moreover $\widetilde F_2=F_2-D$ with $D=\sum_i(P_{A_i}\otimes P_{B_i}\otimes 1\otimes 1)F_2$ for at most $1+\floor{\log_2r}$ pairs of subspaces $A_i\subseteq V_1$, $B_i\subseteq V_2$, the $A_i$ pairwise orthogonal.
So the correction is linear in $F_2$ and is made by operators on single cells.
\item Suppose moreover that $F_2=\sum_{k\le r'}x_k\otimes y_k$ where the $x_k$ are simultaneously diagonal: there are orthonormal families $(u_a)$ in $V_1$ and $(v_a)$ in $V_3$ and numbers $f_k(a)$ with $x_k=\sum_af_k(a)\,u_av_a^*$.
Or suppose that the $y_k$ are simultaneously diagonal in the same sense on the cells $2$ and $4$.
Then (i) holds with $(1+2r')r$ in place of $(1+2r'^3)r$ and without the factor $\sqrt{r+1}$.
This is always the case for $r'=1$, which gives the ranks $3r$ and $2+\floor{\log_2r}$.
\end{enumerate}
\end{theorem}

\begin{proof}
(i) Put $\theta_0=\norm{w}_{\mathrm{op}}$ and $K=F_2=\sum_{k\le r'}x_k\otimes y_k$, a representation with $r'$ terms.
Since $M(K)=M(w)-M(F_1)$ and $M(F_1)$ has rank at most $r$, the inequality of Weyl gives $\sigma_{r+1}(M(K))\le\sigma_1(M(w))=\theta_0$, so $r_0=r^K(\theta_0)\le r$.

If $r_0=0$, we take $D=0$, so $\widetilde F_2=F_2$ and $\widetilde F_1=F_1$.
Then every singular value of $M(K)$ is at most $\theta_0$, and $\norm{K}_2^2\le N_1N_2\theta_0^2$ by \cref{app:PK:lem6}(iv), which is within the bound since $r'\ge 1$ when $K\ne 0$.

Let $r_0\ge 1$, and let $(\varphi_a)$ be the basis and $\theta=\sqrt{r_0+1}\,\theta_0$ the threshold of \cref{app:PK:lem9}, so that $\sum_ag_a\le r'^2r_0$ for $g_a=g^K_\theta(\varphi_a)$.
By \eqref{eq:PK:slabdom} and $\theta\ge\theta_0$ we have $g_a\le r_0$ for every $a$.
For $0\le i\le\floor{\log_2r_0}$ let $A_i$ be the span of the $\varphi_a$ with $2^i\le g_a<2^{i+1}$, let $A_*$ be the span of those with $g_a=0$, and let $B_i\subseteq V_2$ be the space that \cref{app:PK:lem7} gives for the vectors spanning $A_i$; since their counts are below $2^{i+1}$, $\dim B_i\le r'(2^{i+1}-1)$.
Put
\[
D=\sum_{i\le\floor{\log_2r_0}}(P_{A_i}\otimes P_{B_i}\otimes 1\otimes 1)K .
\]
Each summand is $K$ acted on by an operator on cell $1$ and an operator on cell $2$, so across $13\mid 24$ it is $\sum_k(P_{A_i}\otimes 1)x_k\otimes(P_{B_i}\otimes 1)y_k$, of rank at most $r'$.
Hence $\rank_{13\mid 24}D\le r'(1+\floor{\log_2r_0})$.
Across $12\mid 34$ the $i$-th summand has its range in $A_i\otimes B_i$, so
\[
\rank_{12\mid 34}D\le\sum_i\dim A_i\dim B_i\le\sum_i\dim A_i\cdot r'2^{i+1}\le 2r'\sum_ag_a\le 2r'^3r_0 ,
\]
since every basis vector in $A_i$ has $g_a\ge 2^i$.

The spaces $A_i$ and $A_*$ are spanned by disjoint parts of an orthonormal basis of $V_1$ and together span $V_1$.
So
\[
K-D=\sum_i(P_{A_i}\otimes(1-P_{B_i})\otimes 1\otimes 1)K+(P_{A_*}\otimes 1\otimes 1\otimes 1)K
\]
is a sum of pairwise orthogonal tensors.
The last term has the orthogonal pieces $\varphi_a\otimes S^K_{\varphi_a}$ with $g_a=0$, and each such slab has norm at most $\theta\sqrt{N_2}$ by \cref{app:PK:lem6}(iv), so its squared norm is at most $\dim A_*\cdot N_2\theta^2$.
By \cref{app:PK:lem7} the $i$-th term has squared norm at most $r'^2\theta^2\dim A_i\,N_2N_3$.
Adding up, $\norm{K-D}_2^2\le N_1N_2N_3\,r'^2\theta^2$, and $\theta^2=(r_0+1)\theta_0^2\le(r+1)\norm{w}_{\mathrm{op}}^2$.

Put $\widetilde F_2=K-D$ and $\widetilde F_1=F_1+D=w-\widetilde F_2$.
Then $\rank_{13\mid 24}\widetilde F_2\le r'+r'(1+\floor{\log_2r_0})\le r'(2+\floor{\log_2r})$, $\rank_{12\mid 34}\widetilde F_1\le r+2r'^3r_0\le(1+2r'^3)r$, and the norms are as claimed.

(ii) Suppose the $x_k$ are simultaneously diagonal, and extend $(u_a)$ by vectors orthogonal to all $u_a$ to an orthonormal basis of $V_1$.
We have $\langle u_a,x_k\gamma\rangle=f_k(a)\langle v_a,\gamma\rangle$, so the slab at $u_a$ is $\gamma\otimes\delta\mapsto\langle v_a,\gamma\rangle\,y_{f(a)}\delta$ with $y_{f(a)}=\sum_kf_k(a)y_k$, and it has the singular values of $y_{f(a)}$.
The slabs at the added vectors vanish, since these vectors are orthogonal to the ranges of all $x_k$.
The matrix $M(K)$ is the orthogonal sum, over $a$, of the maps $v_a^*\otimes y_{f(a)}$ from $v_a\otimes V_4$ to $u_a\otimes V_2$, so its singular values are those of the $y_{f(a)}$ taken together.
Hence this basis has $\sum_ag^K_{\theta_0}(u_a)=r_0$ exactly.
We run the proof of (i) with this basis and with $\theta=\theta_0$ in place of the basis and the threshold of \cref{app:PK:lem9}.
The same computation gives $\rank_{12\mid 34}D\le 2r'r_0$ and $\norm{K-D}_2\le r'\theta_0\sqrt{N_1N_2N_3}$.
If the $y_k$ are simultaneously diagonal, we exchange the cells $1\leftrightarrow 2$ and $3\leftrightarrow 4$, which preserves both cuts and exchanges the roles of the $x_k$ and the $y_k$.
For $r'=1$ a singular value decomposition of $x_1$ gives the diagonal form.
\end{proof}

\begin{remark}\label{app:PK:rem6}
The proof uses one property of $F_2$: the blocks $K(\varphi,\gamma)$ of its slabs lie in a fixed space of dimension $r'$.
The factor $r'^3$ is the product of the factor $2r'$ from \cref{app:PK:lem7} and of the loss of $r'^2$ dimensions per step in \cref{app:PK:lem8}.
The theorem gains over \cref{src:18.4} when $r'$ is much smaller than $r$.
For $r=r'$ both give $O(r^4)$ terms.
Whether both ranks can be kept linear at the same time, up to logarithmic factors, is open.
\end{remark}

\subsubsection{Three pairings: interleaved bases}\label{sec:app:PK:toy}

On four cells there are three pairings, the cuts $12\mid 34$, $13\mid 24$ and $14\mid 23$.
Let $w=F_1+F_2+F_3$, where $F_1$ has rank at most $r_1$ across $12\mid 34$, and write the two other components as
\[
F_2=\sum_{k\le r_2}x_k(u_1,u_3)\,y_k(u_2,u_4),\qquad F_3=\sum_{l\le r_3}a_l(u_1,u_4)\,b_l(u_2,u_3),\qquad H=F_2+F_3,
\]
with $x_k\colon V_3\to V_1$, $y_k\colon V_4\to V_2$, $a_l\colon V_4\to V_1$ and $b_l\colon V_3\to V_2$ read as matrices.
Then $M(F_2)(\gamma\otimes\delta)=\sum_kx_k\gamma\otimes y_k\delta$, $M(F_3)(\gamma\otimes\delta)=\sum_la_l\delta\otimes b_l\gamma$, and the slab of $H$ at $\varphi\in V_1$ is
\begin{equation}\label{eq:PK:slabH}
S^H_\varphi(\gamma\otimes\delta)=\sum_k\langle\varphi,x_k\gamma\rangle\,y_k\delta+\sum_l\langle\varphi,a_l\delta\rangle\,b_l\gamma .
\end{equation}
Exchanging the cells $3$ and $4$ exchanges the roles of the pairs $(x_k,y_k)$ and $(a_l,b_l)$, and exchanging the cells $1\leftrightarrow 2$ and $3\leftrightarrow 4$ at the same time exchanges $x_k$ with $y_k$ and $a_l$ with $b_l$.
Both exchanges map the cut $12\mid 34$ to itself, so they preserve the singular values of $M(H)$.

To correct $H$ as in \cref{app:PK:thm4} we need an orthonormal basis of cell $1$ with a small slab count for $H$.
The difficulty is that the slab count must be small for two components at once, and these may cancel each other.
In this part we treat the case $r_2=r_3=1$, which shows the mechanism; \cref{sec:app:PK:three} treats general ranks.
So in this part
\[
H=x(u_1,u_3)\,y(u_2,u_4)+a(u_1,u_4)\,b(u_2,u_3).
\]
The slab at a unit vector $\varphi$ has two parts, one governed by the vector $x^*\varphi$ and the singular values of $y$, the other by $a^*\varphi$ and the singular values of $b$.
A good basis must keep both $\norm{x^*\varphi}$ and $\norm{a^*\varphi}$ small for most of its vectors.
An orthonormal basis cannot in general be adapted to the eigenvectors of two positive semidefinite forms at once, but it can be adapted to both up to a factor two in the index.

\begin{lemma}\label{app:PK:lem10}
Let $X$ and $A$ be positive semidefinite operators on an inner product space of dimension $n$, with eigenvalues $\lambda_1\ge\dots\ge\lambda_n$ and $\mu_1\ge\dots\ge\mu_n$.
There is an orthonormal basis $\psi_1,\dots,\psi_n$ with
\[
\langle\psi_t,X\psi_t\rangle\le\lambda_{\ceil{t/2}}\quad\text{and}\quad\langle\psi_t,A\psi_t\rangle\le\mu_{\ceil{t/2}}\qquad(1\le t\le n).
\]
\end{lemma}

\begin{proof}
Choose orthonormal eigenvectors $f^X_1,\dots,f^X_n$ of $X$ and $f^A_1,\dots,f^A_n$ of $A$ in the order of the eigenvalues, and let $F^X_j$ and $F^A_j$ be the spans of the first $j$ of them.
Put $W_0=0$ and, for $t\le n$,
\[
W_{2j-1}=F^X_j+F^A_{j-1},\qquad W_{2j}=F^X_j+F^A_j .
\]
This is an increasing chain, and $W_t$ is $W_{t-1}$ plus one vector $v_t$, namely $f^X_j$ for $t=2j-1$ and $f^A_j$ for $t=2j$.
Let $\psi_t$ be the normalized component of $v_t$ orthogonal to $\psi_1,\dots,\psi_{t-1}$, or any unit vector orthogonal to them if $v_t$ lies in their span.
By induction the span of $\psi_1,\dots,\psi_t$ contains $W_t$, so $\psi_t$ is orthogonal to $W_{t-1}$.
For $t=2j-1$ this means that $\psi_t$ is orthogonal to $F^X_{j-1}$ and to $F^A_{j-1}$.
For $t=2j$ it is orthogonal to $F^X_j\supseteq F^X_{j-1}$ and to $F^A_{j-1}$.
In both cases $\ceil{t/2}=j$, and a unit vector orthogonal to $F^X_{j-1}$ has $\langle\psi,X\psi\rangle\le\lambda_j$, as one sees by expanding it in the eigenvectors of $X$; the same holds for $A$.
\end{proof}

We describe the large singular values of the two components by staircases.

\begin{definition}\label{app:PK:def6}
A staircase is a finite set $S$ of pairs of positive integers such that $(i,j)\in S$, $i'\le i$ and $j'\le j$ imply $(i',j')\in S$.
Its row lengths are $\lambda_s=\#\{j:(s,j)\in S\}$, its transpose is $S^T=\{(j,i):(i,j)\in S\}$, and
\[
L(S)=\max_{p\ge 1}\ \sum_{s\le p}(\lambda_s-p)_+ .
\]
For $\theta>0$ we put $S_x^\theta=\{(i,j):\sigma_i(x)\sigma_j(y)>\theta\}$ and $S_a^\theta=\{(k,l):\sigma_k(a)\sigma_l(b)>\theta\}$.
\end{definition}

Singular values are listed in decreasing order, so $S_x^\theta$ and $S_a^\theta$ are staircases.
The singular values of $M(x\otimes y)$ are the products $\sigma_i(x)\sigma_j(y)$, so $\abs{S_x^\theta}=r^{F_2}(\theta)$, and likewise $\abs{S_a^\theta}=r^{F_3}(\theta)$.
The next lemma says that the other component can cancel only a bounded part of each staircase.

\begin{lemma}\label{app:PK:lem11}
For every $\theta_0>0$,
\[
r^H(\theta_0)\ge\max\Bigl(L(S_x^{\theta_0}),\,L\bigl((S_x^{\theta_0})^T\bigr),\,L(S_a^{\theta_0}),\,L\bigl((S_a^{\theta_0})^T\bigr)\Bigr).
\]
\end{lemma}

\begin{proof}
Let $x=\sum_i\sigma_iu_iv_i^*$ be a singular value decomposition, with $\sigma_i=\sigma_i(x)$ and orthonormal families $(u_i)$ in $V_1$ and $(v_i)$ in $V_3$.
The rows $s$ of $S_x^{\theta_0}$ with $\lambda_s>0$ have $s\le\rank x$, and for $p>\rank x$ the sum in the definition of $L$ is at most its value at $p=\rank x$.
So it suffices to prove $r^H(\theta_0)\ge\sum_{s\le p}(\lambda_s-p)_+$ for $1\le p\le\rank x$.
Fix such a $p$ and let $D\subseteq V_4$ be the space of the vectors $\delta$ with $\langle u_s,a\delta\rangle=0$ for all $s\le p$; its codimension is at most $p$.
For $s,s'\le p$ and $\delta\in D$, \eqref{eq:PK:slabH} gives
\[
S^H_{u_s}(v_{s'}\otimes\delta)=\langle u_s,xv_{s'}\rangle\,y\delta+\langle u_s,a\delta\rangle\,bv_{s'}=\sigma_s\,[s=s']\,y\delta ,
\]
where $[s=s']$ is one if $s=s'$ and zero otherwise.
So the compression of $M(H)$ to the rows $u_s\otimes V_2$ and the columns $v_s\otimes D$, $s\le p$, is the orthogonal sum of the maps $\sigma_s\,y|_D$.
Its singular values are the numbers $\sigma_s\sigma_j(y|_D)$, and $\sigma_j(y|_D)\ge\sigma_{j+p}(y)$ by \cref{app:PK:lem6}(iii).
By \cref{app:PK:lem6}(ii) the compression has no more singular values above $\theta_0$ than $M(H)$, so
\[
r^H(\theta_0)\ge\sum_{s\le p}\#\{j\ge 1:\sigma_s\sigma_{j+p}(y)>\theta_0\}=\sum_{s\le p}(\lambda_s-p)_+ .
\]
The other three bounds follow by the two exchanges of cells described above: the second exchange replaces $S_x^{\theta_0}$ by its transpose, and the first replaces it by $S_a^{\theta_0}$.
\end{proof}

\begin{lemma}\label{app:PK:lem12}
Every staircase $S$ satisfies $\abs{S}\le 6\max(L(S),L(S^T))+1$.
\end{lemma}

\begin{proof}
Let $d$ be the side of the largest square in $S$, that is, the largest $d$ with $\lambda_d\ge d$, and put $m=\max(L(S),L(S^T))$.
No pair $(i,j)$ with $i,j>d$ lies in $S$, since $(d+1,d+1)$ would then lie in $S$.
So $S$ is the union of the square $[d]\times[d]$, the arm of the pairs $(i,j)\in S$ with $i\le d<j$, and the leg of those with $j\le d<i$.
The choice $p=d$ in the definition of $L$ gives $L(S)\ge\sum_{s\le d}(\lambda_s-d)$, which is the size of the arm, and in the same way $L(S^T)$ is at least the size of the leg.
If $d\ge 2$, the choice $p=\floor{d/2}$ gives $L(S)\ge p(d-p)=\floor{d^2/4}\ge(d^2-1)/4$, because $\lambda_s\ge d$ for $s\le d$; for $d\le 1$ this inequality holds trivially.
Hence $d^2\le 4m+1$ and $\abs{S}\le(4m+1)+m+m=6m+1$.
\end{proof}

The constant terms in the next theorem are needed.
If $x=Mp\xi^*$, $y=q\delta^*$, $a=-Mp\delta^*$ and $b=q\xi^*$ for vectors $p,q,\xi,\delta$ and a large number $M$, then $H=0$, while $S_x^\theta$ and $S_a^\theta$ each contain the pair $(1,1)$.

\begin{theorem}\label{app:PK:thm5}
Let $\theta_0>0$ and $r_0=r^H(\theta_0)$.
Then $\abs{S_x^{\theta_0}}+\abs{S_a^{\theta_0}}\le 12r_0+2$.
Moreover every orthonormal basis $(\psi_t)$ of $V_1$ given by \cref{app:PK:lem10} for $X=xx^*$ and $A=aa^*$ satisfies
\[
\sum_tg^H_{2\theta_0}(\psi_t)\le 2\bigl(\abs{S_x^{\theta_0}}+\abs{S_a^{\theta_0}}\bigr)\le 24r_0+4 .
\]
\end{theorem}

\begin{proof}
By \cref{app:PK:lem12,app:PK:lem11}, $\abs{S_x^{\theta_0}}\le 6r_0+1$ and $\abs{S_a^{\theta_0}}\le 6r_0+1$, which is the first assertion.

For a unit vector $\varphi$ put $\xi=\norm{x^*\varphi}$ and $\alpha=\norm{a^*\varphi}$.
By \eqref{eq:PK:slabH} the slab at $\varphi$ is the sum of the two maps $\gamma\otimes\delta\mapsto\langle x^*\varphi,\gamma\rangle\,y\delta$ and $\gamma\otimes\delta\mapsto\langle a^*\varphi,\delta\rangle\,b\gamma$.
The first has the singular values $\xi\sigma_j(y)$ and the second $\alpha\sigma_l(b)$.
By \cref{app:PK:lem6}(i),
\[
g^H_{2\theta_0}(\varphi)\le\#\{j:\xi\sigma_j(y)>\theta_0\}+\#\{l:\alpha\sigma_l(b)>\theta_0\}.
\]
The eigenvalues of $xx^*$ are the numbers $\sigma_i(x)^2$, so for $\varphi=\psi_t$ \cref{app:PK:lem10} gives $\xi^2=\langle\psi_t,xx^*\psi_t\rangle\le\sigma_{\ceil{t/2}}(x)^2$, and likewise $\alpha\le\sigma_{\ceil{t/2}}(a)$.
So $g^H_{2\theta_0}(\psi_t)$ is at most the length of the row $\ceil{t/2}$ of $S_x^{\theta_0}$ plus the length of the same row of $S_a^{\theta_0}$.
Each row index occurs for two values of $t$, which gives the bound $2(\abs{S_x^{\theta_0}}+\abs{S_a^{\theta_0}})$.
\end{proof}

The basis of \cref{app:PK:thm5} depends only on $x$ and $a$, and not on $\theta_0$, $y$ or $b$; \cref{sec:app:PK:star} uses this.
The theorem with the projection of \cref{app:PK:thm7} below gives a regularity statement for $r_2=r_3=1$, \cref{app:PK:cor2}.

\subsubsection{Three pairings: general ranks}\label{sec:app:PK:three}

For general ranks the proof of \cref{app:PK:lem9} does not apply to $H=F_2+F_3$.
A pivot of the chain of $F_2$ meets the columns of the other pivots through $F_3$, so the compression of $M(H)$ to the pivots is not block diagonal.
Instead we build the chain of $F_2$ and the chain of $F_3$ separately and show that the component of the other type cannot hide the pivots.
\Cref{app:PK:lem14} below controls slabs with many large singular values, and \cref{app:PK:lem15} controls many slabs with few.
Both lose a quantity proportional to $r_2r_3$, and the count that they give, \cref{app:PK:thm6}, has the factor $r_2^2r_3^2$.
For this reason the results of this part are stated for $r_2,r_3\ge 1$.
If one of the two ranks is zero there are only two types, and \cref{app:PK:thm4} applies directly.

We keep the notation of \cref{sec:app:PK:toy} and put, for $\varphi\in V_1$, $\gamma\in V_3$ and $\delta\in V_4$,
\[
F_2(\varphi,\gamma)=S^{F_2}_\varphi(\gamma\otimes\cdot)=\sum_k\langle\varphi,x_k\gamma\rangle\,y_k,\qquad F_3(\varphi,\delta)=S^{F_3}_\varphi(\cdot\otimes\delta)=\sum_l\langle\varphi,a_l\delta\rangle\,b_l .
\]
These are linear maps $V_4\to V_2$ and $V_3\to V_2$ in the spans of the $y_k$ and of the $b_l$.
In this part we assume that $y_1,\dots,y_{r_2}$ are linearly independent, and so are $b_1,\dots,b_{r_3}$.
The proofs of \cref{app:PK:thm6,app:PK:thm7} explain why this is no loss of generality.

\begin{definition}\label{app:PK:def7}
A family $(\varphi_s,Z_s)_{s\in\mathcal S}$ is admissible for $F_2$ if the $\varphi_s$ are unit vectors of $V_1$, the $Z_s$ are pairwise orthogonal subspaces of $V_3$ of dimension at most $r_2$, and for every $s$ the linear forms $\gamma\mapsto\langle\varphi_s,x_k\gamma\rangle$, $k\le r_2$, vanish on $Z_s^\perp$ and do not all vanish.
We write $D_s$ for the restriction of $S^{F_2}_{\varphi_s}$ to $Z_s\otimes V_4$.
Admissible families for $F_3$ are defined in the same way with the cells $3$ and $4$ exchanged, that is, with subspaces $Z_s\subseteq V_4$ of dimension at most $r_3$ and the forms $\delta\mapsto\langle\varphi_s,a_l\delta\rangle$.
\end{definition}

\begin{lemma}\label{app:PK:lem13}
Let $(\varphi_s,Z_s)_{s\in\mathcal S}$ be admissible for $F_2$.
\begin{enumerate}[label=(\roman*)]
\item $S^{F_2}_{\varphi_s}$ vanishes on $Z_s^\perp\otimes V_4$, and $g^{F_2}_\theta(\varphi_s)=\#\{i:\sigma_i(D_s)>\theta\}$ for every $\theta>0$.
\item The $\varphi_s$ are linearly independent, so $\abs{\mathcal S}\le N_1$, and every subfamily is admissible.
\item Let $R\colon\C^{\mathcal S}\otimes V_2\to V_1\otimes V_2$ be the map $e_s\otimes\beta\mapsto\varphi_s\otimes\beta$, where $(e_s)$ is the standard basis. Then $\norm{R}_{\mathrm{op}}\le\sqrt{\abs{\mathcal S}}$, and the restriction of $R^*M(F_2)$ to $Z\otimes V_4$, with $Z=\bigoplus_sZ_s$, is the block diagonal map $\bigoplus_sD_s$.
\item The pivots $(\varphi_s,Z_s)_{s\le p}$ of the chain of \cref{app:PK:lem8} for $K=F_2$, at any threshold, form an admissible family for $F_2$.
\end{enumerate}
\end{lemma}

\begin{proof}
(i) The slab at $\varphi_s$ maps $\gamma\otimes\delta$ to $\sum_k\langle\varphi_s,x_k\gamma\rangle y_k\delta$, which vanishes for $\gamma\in Z_s^\perp$.
So the slab is $D_s$ composed with the projection onto $Z_s\otimes V_4$, and the two have the same nonzero singular values.

(ii) Suppose $\sum_sc_s\varphi_s=0$, and let $\gamma\in Z_{s'}$.
For $s\ne s'$ the space $Z_{s'}$ lies in $Z_s^\perp$, so $\langle\varphi_s,x_k\gamma\rangle=0$.
Hence $0=\sum_s\bar c_s\langle\varphi_s,x_k\gamma\rangle=\bar c_{s'}\langle\varphi_{s'},x_k\gamma\rangle$ for all $k$ and all $\gamma\in Z_{s'}$.
The forms $\langle\varphi_{s'},x_k\,\cdot\rangle$ vanish on $Z_{s'}^\perp$ and not all of them vanish, so one of them is nonzero on $Z_{s'}$, and $c_{s'}=0$.
The second claim is clear.

(iii) The norm of $R$ is at most the Euclidean norm of the matrix with the columns $\varphi_s$, which is $\sqrt{\abs{\mathcal S}}$.
We have $R^*(v\otimes\beta)=\sum_s\langle\varphi_s,v\rangle e_s\otimes\beta$, so $R^*M(F_2)=\sum_se_s\otimes S^{F_2}_{\varphi_s}$.
On $Z_{s'}\otimes V_4$ the component with index $s\ne s'$ vanishes by (i), since $Z_{s'}\subseteq Z_s^\perp$, and the component with index $s'$ is $D_{s'}$.

(iv) The $\varphi_s$ are unit vectors, and the $Z_s$ are pairwise orthogonal of dimension at most $r_2$ by \cref{app:PK:lem8}(ii).
By \cref{app:PK:lem8}(iv), $\sum_k\langle\varphi_s,x_k\gamma\rangle y_k=0$ for $\gamma\in Z_s^\perp$; since the $y_k$ are linearly independent, each form $\langle\varphi_s,x_k\,\cdot\rangle$ vanishes on $Z_s^\perp$.
They do not all vanish, since the slab at $\varphi_s$ is not zero.
\end{proof}

The next two lemmas show that $F_3$ cannot cancel the large singular values of the slabs of an admissible family for $F_2$, beyond a loss that depends only on the ranks.
In the first, the loss is a number of singular values for each slab, which is small compared with fat slabs.
In the second, the loss is a fixed number for the whole family, which is small compared with the total count of many thin slabs.

\begin{lemma}\label{app:PK:lem14}
Let $(\varphi_s,Z_s)_{s\in\mathcal S}$ be admissible for $F_2$ and let $\theta>0$.
Then
\[
r^H\bigl(\theta/\sqrt{\abs{\mathcal S}}\bigr)\ \ge\ \sum_{s\in\mathcal S}\bigl(g^{F_2}_\theta(\varphi_s)-r_2r_3\abs{\mathcal S}\bigr)_+ .
\]
\end{lemma}

\begin{proof}
Let $E\subseteq V_4$ be the space of the vectors $\delta$ with $\langle\varphi_s,a_l\delta\rangle=0$ for all $s\in\mathcal S$ and $l\le r_3$; its codimension is at most $r_3\abs{\mathcal S}$.
For $\delta\in E$ we have $S^{F_3}_{\varphi_s}(\gamma\otimes\delta)=\sum_l\langle\varphi_s,a_l\delta\rangle b_l\gamma=0$.
So the restriction of $R^*M(H)=R^*M(F_2)+R^*M(F_3)$ to $Z\otimes E$ equals that of $R^*M(F_2)$, which by \cref{app:PK:lem13}(iii) is the block diagonal map $\bigoplus_sD_s|_{Z_s\otimes E}$.
The space $Z_s\otimes E$ has codimension at most $\dim Z_s\cdot r_3\abs{\mathcal S}\le r_2r_3\abs{\mathcal S}$ in $Z_s\otimes V_4$, so by \cref{app:PK:lem6}(iii) and \cref{app:PK:lem13}(i) the block $D_s|_{Z_s\otimes E}$ has at least $(g^{F_2}_\theta(\varphi_s)-r_2r_3\abs{\mathcal S})_+$ singular values above $\theta$.
On the other hand, by \cref{app:PK:lem6}(ii) and $\norm{R^*}_{\mathrm{op}}\le\sqrt{\abs{\mathcal S}}$, the restriction of $R^*M(H)$ to $Z\otimes E$ has at most $r^H(\theta/\sqrt{\abs{\mathcal S}})$ singular values above $\theta$.
\end{proof}

\begin{lemma}\label{app:PK:lem15}
Let $(\varphi_s,Z_s)_{s\in\mathcal S}$ be admissible for $F_2$, let $\theta>0$, put $\rho=\max_sg^{F_2}_\theta(\varphi_s)$ and $\kappa_2=1+r_2^{3/2}$.
Then
\[
r^H\bigl(\theta/\sqrt{\abs{\mathcal S}}\bigr)\ \ge\ \sum_{s\in\mathcal S}g^{F_2}_{\kappa_2\theta}(\varphi_s)-r_2^3r_3\rho^2 .
\]
\end{lemma}

\begin{proof}
Step 1: one small space of cell $2$.
For each $s$ choose an orthonormal basis $(\gamma_{s,j})_j$ of $Z_s$.
The maps $F_2(\varphi_s,\gamma_{s,j})$ lie in the span of the $y_k$, of dimension at most $r_2$.
As in the proof of \cref{app:PK:lem7}, choose among them maps $G_1,\dots,G_{\rho'}$, with $\rho'\le r_2$, by \cref{app:PK:lem6}(vi), so that every $F_2(\varphi_s,\gamma_{s,j})$ is a combination of them with coefficients of absolute value at most one.
Each chosen map is the restriction of a block $D_s$ to $\gamma_{s,j}\otimes V_4$, so it has at most $\rho$ singular values above $\theta$.
Let $B\subseteq V_2$ be the sum of the spans of the left singular vectors of the chosen maps with singular values above $\theta$; then $\dim B\le r_2\rho$.
As in \cref{app:PK:lem7}, $\norm{(1-P_B)F_2(\varphi_s,\gamma_{s,j})}_{\mathrm{op}}\le r_2\theta$ for all $s$ and $j$.
The map $(1-P_B)D_s$ is the concatenation of the at most $r_2$ maps $(1-P_B)F_2(\varphi_s,\gamma_{s,j})$, so by \cref{app:PK:lem6}(v) its norm is at most $\sqrt{r_2}\,r_2\theta=r_2^{3/2}\theta$.
Since $D_s=P_BD_s+(1-P_B)D_s$ and $\kappa_2\theta=\theta+r_2^{3/2}\theta$, \cref{app:PK:lem6}(i) gives
\begin{equation}\label{eq:PK:thin1}
\#\{i:\sigma_i(P_BD_s)>\theta\}\ \ge\ g^{F_2}_{\kappa_2\theta}(\varphi_s).
\end{equation}

Step 2: removing $F_3$.
Let $E'\subseteq V_3$ be the space of the vectors $\gamma$ with $P_Bb_l\gamma=0$ for all $l\le r_3$; its codimension is at most $r_3\dim B\le r_2r_3\rho$.
For $\gamma\in E'$ we have $P_BS^{F_3}_{\varphi_s}(\gamma\otimes\delta)=\sum_l\langle\varphi_s,a_l\delta\rangle P_Bb_l\gamma=0$.
Put $Z=\bigoplus_sZ_s$ and $Z_0=Z\cap E'$, and let $R_B$ be the restriction of $R$ to $\C^{\mathcal S}\otimes B$, so that $R_B^*=(1\otimes P_B)R^*$ with values in $\C^{\mathcal S}\otimes B$.
Let $\mathfrak D=\bigoplus_sP_BD_s$, a map from $Z\otimes V_4$ to $\C^{\mathcal S}\otimes B$.
By \cref{app:PK:lem13}(iii) and the vanishing just shown, $R_B^*M(H)$ and $\mathfrak D$ agree on $Z_0\otimes V_4$.

Step 3: the difference has small rank.
For $\gamma\in Z$ write $\gamma=\sum_s\gamma_s$ with $\gamma_s\in Z_s$.
The form $\langle\varphi_s,x_k\,\cdot\rangle$ vanishes on $Z_{s'}$ for $s'\ne s$, so $\langle\varphi_s,x_k\gamma_s\rangle=\langle\varphi_s,x_k\gamma\rangle$, and
\[
\mathfrak D(\gamma\otimes\delta)=\sum_se_s\otimes\sum_k\langle\varphi_s,x_k\gamma\rangle P_By_k\delta=\sum_{k\le r_2}X_k\gamma\otimes P_By_k\delta ,
\]
where $X_k\colon Z\to\C^{\mathcal S}$ is the map $\gamma\mapsto(\langle\varphi_s,x_k\gamma\rangle)_s$.
Let $Q_0=P_Z-P_{Z_0}$, the projection onto the orthogonal complement of $Z_0$ in $Z$, of rank at most $r_2r_3\rho$.
Then
\[
\mathfrak D-\mathfrak D(P_{Z_0}\otimes 1)=\mathfrak D(Q_0\otimes 1)=\sum_{k\le r_2}X_kQ_0\otimes P_By_k ,
\]
and each term has rank at most $\rank Q_0\cdot\dim B\le r_2r_3\rho\cdot r_2\rho$, so the difference has rank at most $r_2^3r_3\rho^2$.

Step 4: the count.
The map $\mathfrak D$ is block diagonal, so its singular values are those of the blocks $P_BD_s$, and by \eqref{eq:PK:thin1} it has at least $\sum_sg^{F_2}_{\kappa_2\theta}(\varphi_s)$ singular values above $\theta$.
By Step 3 and \cref{app:PK:lem6}(i), $\mathfrak D(P_{Z_0}\otimes 1)$ has at least this number minus $r_2^3r_3\rho^2$ singular values above $\theta$.
These are the singular values of the restriction of $\mathfrak D$ to $Z_0\otimes V_4$, which by Step 2 is the restriction of $R_B^*M(H)$.
Since $\norm{R_B}_{\mathrm{op}}\le\sqrt{\abs{\mathcal S}}$, \cref{app:PK:lem6}(ii) bounds their number by $r^H(\theta/\sqrt{\abs{\mathcal S}})$.
\end{proof}

By the exchange of the cells $3$ and $4$, both lemmas hold for admissible families for $F_3$, with $F_2$ and $F_3$ exchanged, $\kappa_3=1+r_3^{3/2}$ in place of $\kappa_2$, and the losses $r_2r_3\abs{\mathcal S}$ and $r_3^3r_2\rho^2$.

The two lemmas are combined by sorting the slabs of a family into levels by the size of their counts.
If a level has few members, \cref{app:PK:lem14} bounds it directly.
If it has many members, \cref{app:PK:lem14} applied to a part of the level shows that the counts on this level are at most of order $\sqrt{r_2r_3R}$, and then the quadratic loss of \cref{app:PK:lem15} is linear in $R$.

\begin{proposition}\label{app:PK:prop1}
Let $(\varphi_s,Z_s)_{s\in\mathcal S_0}$ be admissible for $F_2$ and let $\theta>0$.
Put $R=r^H(\theta/\sqrt{N_1})$, $c_w=r_2r_3$, $c_t=r_2^3r_3$ and $L=1+\floor{\log_2(R+c_w)}$.
Then
\[
\sum_{s\in\mathcal S_0}g^{F_2}_{\kappa_2\theta}(\varphi_s)\ \le\ 33\,c_tc_w\,L\,(R+c_w)=33\,r_2^4r_3^2\,L\,(R+r_2r_3).
\]
\end{proposition}

\begin{proof}
Every subfamily is admissible and has at most $N_1$ members by \cref{app:PK:lem13}(ii), so for every subfamily $\mathcal S$ the left sides of \cref{app:PK:lem14,app:PK:lem15} are at most $r^H(\theta/\sqrt{N_1})=R$.
\Cref{app:PK:lem14} for one member gives $g^{F_2}_\theta(\varphi_s)\le R+c_w$ for every $s$.
For $i\ge 0$ let $\mathcal S_i=\{s:2^i\le g^{F_2}_\theta(\varphi_s)<2^{i+1}\}$, let $n_i=\abs{\mathcal S_i}$, and let $G_i=\sum_{s\in\mathcal S_i}g^{F_2}_{\kappa_2\theta}(\varphi_s)$.
Members with $g^{F_2}_\theta(\varphi_s)=0$ contribute nothing, since $\kappa_2\ge 1$, and the nonempty levels have $2^i\le R+c_w$, so there are at most $L$ of them.
We bound each $G_i$ in one of three cases.

Case A: $2^i\ge 2c_wn_i$.
\Cref{app:PK:lem14} for $\mathcal S_i$ gives $R\ge n_i(2^i-c_wn_i)\ge n_i2^{i-1}$, and $G_i<n_i2^{i+1}\le 4R$.

Case B: $2c_w\le 2^i<2c_wn_i$.
Let $m=\floor{2^i/(2c_w)}$, so that $1\le m\le n_i$ and $c_wm\le 2^{i-1}$.
\Cref{app:PK:lem14} for a subfamily of $\mathcal S_i$ with $m$ members gives $R\ge m(2^i-c_wm)\ge m2^{i-1}$, and since $m\ge 2^i/(4c_w)$ this gives $R\ge 4^i/(8c_w)$.
\Cref{app:PK:lem15} for $\mathcal S_i$, with $\rho<2^{i+1}$, gives $G_i\le R+c_t4^{i+1}\le R+32c_tc_wR=(1+32c_tc_w)R$.

Case C: $2^i<2c_w$.
\Cref{app:PK:lem15} gives $G_i\le R+c_t4^{i+1}<R+16c_tc_w^2$.

Since $c_t,c_w\ge 1$, each of the three bounds is at most $33c_tc_w(R+c_w)$, and summing over the at most $L$ levels proves the claim.
\end{proof}

\begin{theorem}\label{app:PK:thm6}
Let $r_2,r_3\ge 1$, let $\theta_0>0$, $r_0=r^H(\theta_0)$, and
\[
\theta^*=\bigl(2+r_2^{3/2}+r_3^{3/2}\bigr)\sqrt{N_1}\,\theta_0 .
\]
Then $V_1$ has an orthonormal basis $(\varphi_a)$ with
\[
\sum_ag^H_{\theta^*}(\varphi_a)\le C_{23}\,L\,(r_0+r_2r_3),\qquad C_{23}=33\,r_2^2r_3^2(r_2^2+r_3^2)^2,\quad L=1+\floor{\log_2(r_0+r_2r_3)} .
\]
\end{theorem}

\begin{proof}
First we reduce to linearly independent factors.
A tensor of rank $r'_2\le r_2$ across $13\mid 24$ can be written with $r'_2$ terms whose factors $y_k$ on the cells $2,4$ are linearly independent; if $r'_2=0$ we write it as one term $x_1\otimes y_1$ with $x_1=0$ and any $y_1\ne 0$.
The same holds for $F_3$.
The constant $C_{23}$, the number $L$ and the threshold $\theta^*$ increase with $r_2$ and $r_3$, and a larger threshold gives a smaller slab count.
So it suffices to prove the theorem for these representations, and we assume that the $y_k$ and the $b_l$ are linearly independent, with $r_2,r_3\ge 1$ terms.

Put $\theta=\sqrt{N_1}\,\theta_0$, $\theta_2=\kappa_2\theta$ and $\theta_3=\kappa_3\theta$, so that $\theta^*=\theta_2+\theta_3$.
Run the chain of \cref{app:PK:lem8} for $K=F_2$ at the threshold $\theta_2$.
It gives subspaces $\Phi^{(j)}$ with steps of codimension at most $r_2^2$ and pivots $\varphi_j$ with the counts $\rho_j=g^{F_2}_{\theta_2}(\varphi_j)$, and we put $\rho_j=0$ beyond the last step.
The pivots form an admissible family for $F_2$ by \cref{app:PK:lem13}(iv), so \cref{app:PK:prop1}, with $r^H(\theta/\sqrt{N_1})=r_0$, gives
\[
\sum_j\rho_j\le 33\,r_2^4r_3^2\,L\,(r_0+r_2r_3).
\]
In the same way, with the cells $3$ and $4$ exchanged, the chain for $F_3$ at the threshold $\theta_3$ gives subspaces $\Psi^{(j)}$ with steps of codimension at most $r_3^2$ and counts $\tau_j$ with $\sum_j\tau_j\le 33\,r_3^4r_2^2\,L\,(r_0+r_2r_3)$.
We extend both chains by constant terms after their last steps.

Interleave the two chains by intersections:
\[
\Omega_{2j-2}=\Phi^{(j)}\cap\Psi^{(j)},\qquad\Omega_{2j-1}=\Phi^{(j+1)}\cap\Psi^{(j)}\qquad(j\ge 1).
\]
This is a decreasing chain starting at $\Omega_0=V_1$.
The step from $\Omega_{2j-2}$ to $\Omega_{2j-1}$ has codimension at most that of $\Phi^{(j+1)}$ in $\Phi^{(j)}$, hence at most $r_2^2$, and the step from $\Omega_{2j-1}$ to $\Omega_{2j}$ has codimension at most $r_3^2$.
Take orthonormal bases of the spaces $\Omega_{t-1}\ominus\Omega_t$ and of the last space $\Omega_\infty$ of the chain; together they form an orthonormal basis of $V_1$.
A basis vector $\varphi$ in $\Omega_{2j-2}\ominus\Omega_{2j-1}$ or in $\Omega_{2j-1}\ominus\Omega_{2j}$ is a unit vector of $\Phi^{(j)}\cap\Psi^{(j)}$.
So $g^{F_2}_{\theta_2}(\varphi)\le\rho_j$ and $g^{F_3}_{\theta_3}(\varphi)\le\tau_j$ by \cref{app:PK:lem8}(i), and since $S^H_\varphi=S^{F_2}_\varphi+S^{F_3}_\varphi$, \cref{app:PK:lem6}(i) gives
\[
g^H_{\theta^*}(\varphi)\le g^{F_2}_{\theta_2}(\varphi)+g^{F_3}_{\theta_3}(\varphi)\le\rho_j+\tau_j .
\]
At most $r_2^2+r_3^2$ basis vectors belong to the index $j$.
On $\Omega_\infty$ both counts vanish, again by \cref{app:PK:lem8}(i).
Hence
\[
\sum_ag^H_{\theta^*}(\varphi_a)\le(r_2^2+r_3^2)\sum_j(\rho_j+\tau_j)\le(r_2^2+r_3^2)\cdot 33\,r_2^2r_3^2(r_2^2+r_3^2)\,L\,(r_0+r_2r_3),
\]
which is the claim.
\end{proof}

The count of \cref{app:PK:thm6} is linear in $r_0$ for fixed $r_2$ and $r_3$, with a threshold that is larger than $\theta_0$ by a factor polynomial in the dimensions.
For $r_2r_3=0$ the constant $C_{23}$ vanishes, and the bound would claim a slab count zero.
This fails as soon as $M(H)$ has a singular value above $\sqrt{N_1}\,\theta^*$: for an orthonormal basis $(\varphi_a)$ of $V_1$ the map $M(H)^*M(H)$ is the sum of the maps $(S^H_{\varphi_a})^*S^H_{\varphi_a}$, so $\norm{M(H)}_{\mathrm{op}}^2\le N_1\max_a\norm{S^H_{\varphi_a}}_{\mathrm{op}}^2$.
This is the reason for the hypothesis of positive rank.

To turn a small slab count into a correction we need the analogue of \cref{app:PK:lem7} for $H$.
The blocks of the slabs of $H$ are no longer in a fixed small space, but they differ from such a space by maps of bounded rank.

\begin{lemma}\label{app:PK:lem16}
Let $\varphi_1,\dots,\varphi_q$ be orthonormal vectors of $V_1$ with span $A$, let $\theta>0$, and let $g=\max_ag^H_\theta(\varphi_a)$.
There is a subspace $B\subseteq V_2$ with $\dim B\le(r_2+r_3)g+2r_2r_3$ and
\[
\norm{(P_A\otimes(1-P_B)\otimes 1\otimes 1)H}_2\le(r_2+r_3)\,\theta\sqrt{q\,N_3N_4} .
\]
\end{lemma}

\begin{proof}
Fix orthonormal bases $(\gamma_c)$ of $V_3$ and $(\delta_d)$ of $V_4$.
By \eqref{eq:PK:slabH} the column $\gamma_c\otimes\delta_d$ of the slab at $\varphi_a$ is
\[
S^H_{\varphi_a}(\gamma_c\otimes\delta_d)=F_2(\varphi_a,\gamma_c)\delta_d+F_3(\varphi_a,\delta_d)\gamma_c .
\]
The maps $F_2(\varphi_a,\gamma_c)$ lie in a space of dimension at most $r_2$, and the maps $F_3(\varphi_a,\delta_d)$ in one of dimension at most $r_3$.
By \cref{app:PK:lem6}(vi) choose generators $F_2(\varphi_{a_j},\gamma_{c_j})$, at most $r_2$ of them, and $F_3(\varphi_{a'_j},\delta_{d_j})$, at most $r_3$ of them, so that every map of each family is a combination of its generators with coefficients of absolute value at most one.
A generator $F_2(\varphi,\gamma_c)$ is the restriction of the slab at $\varphi$ to $\gamma_c\otimes V_4$ minus the map $\delta\mapsto F_3(\varphi,\delta)\gamma_c=\sum_l\langle\varphi,a_l\delta\rangle b_l\gamma_c$, which has rank at most $r_3$.
By \cref{app:PK:lem6}(i) and (ii) it has at most $g+r_3$ singular values above $\theta$.
In the same way a generator $F_3(\varphi,\delta_d)$ differs from the restriction of the slab to $V_3\otimes\delta_d$ by a map of rank at most $r_2$, and has at most $g+r_2$ singular values above $\theta$.
Let $B$ be the sum of the spans of the left singular vectors of all generators with singular values above $\theta$.
Then $\dim B\le r_2(g+r_3)+r_3(g+r_2)=(r_2+r_3)g+2r_2r_3$, and $\norm{(1-P_B)G}_{\mathrm{op}}\le\theta$ for every generator $G$.
Every column of every slab of the group is a combination, with coefficients of absolute value at most one, of columns of the $r_2+r_3$ generators, so $(1-P_B)$ maps it to a vector of norm at most $(r_2+r_3)\theta$.
There are $qN_3N_4$ such columns, and $(P_A\otimes(1-P_B)\otimes 1\otimes 1)H$ has the orthogonal pieces $\varphi_a\otimes(1-P_B)S^H_{\varphi_a}$, which gives the bound.
\end{proof}

The correction for the three pairings is a projection of $H$ by operators on the cells $1$ and $2$, built from the basis of \cref{app:PK:thm6} and the spaces of \cref{app:PK:lem16}.
Both remaining cuts $13\mid 24$ and $14\mid 23$ separate the cells $1$ and $2$, so the corrected components keep their types, with ranks multiplied by the number of terms of the projection.
What remains is a bounded sum of two crossing types, which \cref{app:PK:thm4} handles.

\begin{theorem}\label{app:PK:thm7}
Let $w=F_1+F_2+F_3$ on four cells, where $F_1$, $F_2$ and $F_3$ have ranks at most $r_1$, $r_2$ and $r_3$ across $12\mid 34$, $13\mid 24$ and $14\mid 23$, with $r_1,r_2,r_3\ge 1$ and arbitrary norms.
Put
\[
k=1+\floor{\log_2r_1},\quad L=1+\floor{\log_2(r_1+r_2r_3)},\quad\Lambda=(r_2+r_3)\bigl(2+r_2^{3/2}+r_3^{3/2}\bigr),
\]
and let $C_{23}$ be as in \cref{app:PK:thm6}.
Then $w=\widetilde F_1+\widetilde F_2+\widetilde F_3$, with $\widetilde F_j$ across the same cut as $F_j$ and
\begin{gather*}
\rank\widetilde F_1\le r_1+(r_2+r_3+2r_2r_3)\,C_{23}\,L\,(r_1+r_2r_3),\\
\rank\widetilde F_2\le\bigl(1+2((k+1)r_3)^3\bigr)(k+1)r_2,\qquad\rank\widetilde F_3\le(k+1)r_3\bigl(2+\floor{\log_2((k+1)r_2)}\bigr),\\
\norm{\widetilde F_1}_2\le(1+\Lambda N)\norm{w}_2,\qquad\norm{\widetilde F_2}_2,\ \norm{\widetilde F_3}_2\le 2(k+1)^{3/2}r_3\sqrt{r_2+1}\,\Lambda N^{3/2}\norm{w}_2 .
\end{gather*}
Moreover $\widetilde F_1=F_1+\Pi H$ with $\Pi=\sum_{i<k}P_{A_i}\otimes P_{B_i}\otimes 1\otimes 1$ for pairwise orthogonal subspaces $A_i\subseteq V_1$ and subspaces $B_i\subseteq V_2$, so the correction of $F_1$ is linear in $H$ and is made by operators on single cells.
By the exchanges of cells, any of the three types can play the role of $F_1$.
\end{theorem}

\begin{proof}
As in the proof of \cref{app:PK:thm6} we may write $F_2$ and $F_3$ with linearly independent factors on the cells $2,4$ and $2,3$ and with at most $r_2$ and $r_3$ terms, at least one each; all bounds of the theorem increase with $r_2$ and $r_3$.

Let $\theta_0=\norm{w}_{\mathrm{op}}$.
Since $M(H)=M(w)-M(F_1)$, the inequality of Weyl gives $r_0=r^H(\theta_0)\le r_1$.
Take the basis $(\varphi_a)$ of \cref{app:PK:thm6} with its threshold $\theta^*$, and put $g_a=g^H_{\theta^*}(\varphi_a)$ and $\Gamma=\sum_ag_a\le C_{23}L(r_0+r_2r_3)$.
By \eqref{eq:PK:slabdom} and $\theta^*\ge\theta_0$ we have $g_a\le r_0$.

Step 1: the projection.
For $0\le i\le\floor{\log_2r_0}$ let $A_i$ be the span of the $\varphi_a$ with $2^i\le g_a<2^{i+1}$, let $q_i=\dim A_i$, and let $B_i$ be the space of \cref{app:PK:lem16} for these vectors and the threshold $\theta^*$.
Since $g<2^{i+1}$ on this group and $r_2,r_3\ge 1$,
\[
\dim B_i\le(r_2+r_3)(2^{i+1}-1)+2r_2r_3\le 2^i(r_2+r_3+2r_2r_3),
\]
where the second inequality is $(2^i-1)(2r_2r_3-r_2-r_3)\ge 0$.
Let $A_\infty$ be the span of the $\varphi_a$ with $g_a=0$, and $\Pi=\sum_iP_{A_i}\otimes P_{B_i}\otimes 1\otimes 1$; there are at most $1+\floor{\log_2r_0}\le k$ terms.
Then
\[
\rank_{12\mid 34}\Pi H\le\sum_iq_i\dim B_i\le(r_2+r_3+2r_2r_3)\sum_iq_i2^i\le(r_2+r_3+2r_2r_3)\,\Gamma .
\]
The tensor $w'=(1-\Pi)H$ is the sum of the pairwise orthogonal tensors $(P_{A_i}\otimes(1-P_{B_i})\otimes 1\otimes 1)H$ and $(P_{A_\infty}\otimes 1\otimes 1\otimes 1)H$.
By \cref{app:PK:lem16} the first ones have squared norms at most $(r_2+r_3)^2\theta^{*2}q_iN_3N_4$.
The last one has the orthogonal pieces $\varphi_a\otimes S^H_{\varphi_a}$ with $g_a=0$, and by \cref{app:PK:lem6}(iv) a slab with no singular value above $\theta^*$ has norm at most $\theta^*\sqrt{N_3N_4}$.
Hence
\[
\norm{w'}_2\le(r_2+r_3)\,\theta^*\sqrt{N_1N_3N_4}=\Lambda N_1\sqrt{N_3N_4}\,\theta_0\le\Lambda N\norm{w}_{\mathrm{op}} .
\]
Put $\widetilde F_1=F_1+\Pi H=w-w'$.
Its rank across $12\mid 34$ is at most $r_1+(r_2+r_3+2r_2r_3)C_{23}L(r_0+r_2r_3)$, which gives the first bound since $r_0\le r_1$, and $\norm{\widetilde F_1}_2\le\norm{w}_2+\norm{w'}_2\le(1+\Lambda N)\norm{w}_2$.

Step 2: the other two types survive.
Each term $P_{A_i}\otimes P_{B_i}$ of $\Pi$ acts on the cells $1$ and $2$ separately, and both cuts $13\mid 24$ and $14\mid 23$ separate these cells.
So $(P_{A_i}\otimes P_{B_i}\otimes 1\otimes 1)F_2$ has rank at most $r_2$ across $13\mid 24$, and similarly for $F_3$.
Hence $w'=F'_2+F'_3$ with $F'_j=(1-\Pi)F_j$, where $F'_2$ has rank at most $(k+1)r_2$ across $13\mid 24$ and $F'_3$ has rank at most $(k+1)r_3$ across $14\mid 23$.

Step 3: two crossing types.
Rename the cells $1,3,4,2$ as $1,2,3,4$.
Then $13\mid 24$ becomes $12\mid 34$ and $14\mid 23$ becomes $13\mid 24$.
Apply \cref{app:PK:thm4} to $w'=F'_2+F'_3$ with $r=(k+1)r_2$ and $r'=(k+1)r_3$, and let $\widetilde F_2$ and $\widetilde F_3$ be the two components that it gives.
Their ranks are $(1+2r'^3)r$ and $r'(2+\floor{\log_2r})$, which are the bounds of the theorem.
For the norms, the product of the dimensions of the renamed cells $1,2,3$ is $N_1N_3N_4\le N$, and $\norm{w'}_{\mathrm{op}}\le\norm{w'}_2\le\Lambda N\norm{w}_2$, so
\[
\norm{\widetilde F_3}_2\le(k+1)r_3\sqrt{((k+1)r_2+1)N}\cdot\Lambda N\norm{w}_2\le(k+1)^{3/2}r_3\sqrt{r_2+1}\,\Lambda N^{3/2}\norm{w}_2 ,
\]
and $\norm{\widetilde F_2}_2\le\norm{w'}_2+\norm{\widetilde F_3}_2$ is at most twice this bound.
\end{proof}

For $r_2=r_3=1$ the count of \cref{app:PK:thm5} can replace that of \cref{app:PK:thm6}, with a threshold that does not grow with $N_1$.
This gives a bound that is linear in $r_1$ with explicit constants.

\begin{corollary}\label{app:PK:cor2}
Let $w=F_1+x\otimes y+a\otimes b$ on four cells, with $x\otimes y$ the table $x(u_1,u_3)y(u_2,u_4)$, $a\otimes b$ the table $a(u_1,u_4)b(u_2,u_3)$, $\rank_{12\mid 34}F_1\le r_1$, $r_1\ge 1$, and arbitrary norms.
Put $\kappa=2+\floor{\log_2r_1}$.
Then $w=\widetilde F_1+\widetilde F_2+\widetilde F_3$ with
\[
\rank_{12\mid 34}\widetilde F_1\le 97r_1+16,\qquad\rank_{13\mid 24}\widetilde F_2\le(1+2\kappa^3)\kappa,\qquad\rank_{14\mid 23}\widetilde F_3\le\kappa\bigl(2+\floor{\log_2\kappa}\bigr),
\]
and all three components of norm at most $20\,\kappa^{3/2}N^{3/2}\norm{w}_2$.
\end{corollary}

\begin{proof}
We follow the proof of \cref{app:PK:thm7} with $r_2=r_3=1$, replacing the basis of \cref{app:PK:thm6} by a basis of \cref{app:PK:thm5} and the threshold $\theta^*$ by $2\theta_0$, where $\theta_0=\norm{w}_{\mathrm{op}}$.
Then $r_0=r^H(\theta_0)\le r_1$, $g_a=g^H_{2\theta_0}(\varphi_a)\le r_0$, and $\sum_ag_a\le 24r_0+4$.
For the group with $2^i\le g_a<2^{i+1}$, \cref{app:PK:lem16} gives $\dim B_i\le 2(2^{i+1}-1)+2\le 2^{i+2}$, so
\[
\rank_{12\mid 34}\Pi H\le\sum_iq_i2^{i+2}\le 4\sum_ag_a\le 96r_0+16 ,
\]
and $\widetilde F_1=F_1+\Pi H$ has rank at most $97r_1+16$.
The norm bound of Step 1 becomes $\norm{w'}_2\le 2\cdot 2\theta_0\sqrt{N_1N_3N_4}\le 4\sqrt N\norm{w}_2$, so $\norm{\widetilde F_1}_2\le 5\sqrt N\norm{w}_2$.
There are at most $k=1+\floor{\log_2r_1}$ terms in $\Pi$, so $F'_2$ and $F'_3$ have ranks at most $k+1=\kappa$.
\Cref{app:PK:thm4} with $r=r'=\kappa$ gives the two other ranks, and
\[
\norm{\widetilde F_3}_2\le\kappa\sqrt{(\kappa+1)N}\cdot 4\sqrt N\norm{w}_2\le 4\sqrt2\,\kappa^{3/2}N\norm{w}_2,\qquad\norm{\widetilde F_2}_2\le\norm{w'}_2+\norm{\widetilde F_3}_2\le 10\,\kappa^{3/2}N\norm{w}_2 .
\]
All three bounds are at most $20\kappa^{3/2}N^{3/2}\norm{w}_2$.
\end{proof}

\begin{remark}\label{app:PK:rem7}
\Cref{app:PK:thm7} is linear in $r_1$ for fixed $r_2$ and $r_3$, but not in all three ranks.
For $r_2,r_3\le s$ and $r_1=h\ge s^2$ the rank of $\widetilde F_1$ is $h\cdot O(s^{10}\log h)$, and the other two ranks are $O(s^4\log^4h)$.
For three equal ranks $r$ the bound for $\widetilde F_1$ is of order $r^{12}\log r$.
Whether the three ranks can be kept linear at the same time is open.
\end{remark}

\subsubsection{The star on five cells}\label{sec:app:PK:star}

The next configuration of three pairwise crossing cuts after the three pairings is the star.
It has five cells $1,2,3,4,e$ and the cuts
\[
\pi_1=12\mid 34e,\qquad\pi_2=13\mid 24e,\qquad\pi_3=14\mid 23e .
\]
The extra cell $e$ lies on the side of cell $2$ in all three cuts.
We keep the notation of \cref{sec:app:PK:toy}, now with $M(T)$ the matrix of a tensor across $\pi_1$, read as a map $V_3\otimes V_4\otimes V_e\to V_1\otimes V_2$, and slabs $S^T_\varphi=(\varphi^*\otimes 1)M(T)$.
As in \cref{sec:app:PK:toy} we consider components of rank one across $\pi_2$ and $\pi_3$:
\[
H=x(u_1,u_3)\,y(u_2,u_4,u_e)+a(u_1,u_4)\,b(u_2,u_3,u_e),
\]
with $x\colon V_3\to V_1$, $a\colon V_4\to V_1$, $y\colon V_4\otimes V_e\to V_2$ and $b\colon V_3\otimes V_e\to V_2$, so that
\begin{equation}\label{eq:PK:starM}
M(H)(\gamma\otimes\delta\otimes\varepsilon)=x\gamma\otimes y(\delta\otimes\varepsilon)+a\delta\otimes b(\gamma\otimes\varepsilon).
\end{equation}
For a basis $(e_\alpha)$ of $V_1$ with dual basis $(\varphi_\alpha)$, over any field, the slabs are $S_\alpha=(\varphi_\alpha\otimes 1)M(H)$, and $M(H)=\sum_\alpha e_\alpha\otimes S_\alpha$.

The arguments for the three pairings fail on the star at a definite point.
On four cells the two other components can share only a few vectors of each cell.
On the star they can share a common part whose factor on the cells $2$ and $e$ is an arbitrary matrix.

\begin{example}\label{app:PK:ex1}
Let the spaces be real, let $p\in V_1$, $\xi\in V_3$ and $\delta\in V_4$ be nonzero vectors, let $g$ be a table on the cells $2$ and $e$ of rank at least two, and let $M>0$.
The tensor $C=p(u_1)\xi(u_3)\delta(u_4)g(u_2,u_e)$ has rank one across $\pi_2$ and across $\pi_3$, and rank $\rank g$ across $\pi_1$.
Put $F_2=MC$ and $F_3=-MC$.
They are of the form above, with $x=Mp\xi^T$, $y(u_2,u_4,u_e)=\delta(u_4)g(u_2,u_e)$, $a=-Mp\delta^T$ and $b(u_2,u_3,u_e)=\xi(u_3)g(u_2,u_e)$, and $H=F_2+F_3=0$.
The slab of $F_2$ at $p/\norm p$ vanishes on $\xi^\perp\otimes V_4\otimes V_e$, and on $\xi\otimes V_4\otimes V_e$ it has the $\rank g$ nonzero singular values $M\norm p\norm\xi\norm\delta\sigma_i(g)$.
For large $M$, the inequality of \cref{app:PK:lem14} for this single slab, with $Z=\spn\{\xi\}$, would give $r^H(\theta)\ge\rank g-1\ge 1$, while $r^H=0$.
In the proofs of \cref{app:PK:lem14,app:PK:lem15}, the step that removes the other component restricts one cell to a subspace of small codimension; on the star this subspace is tensored with $V_e$, and the loss is multiplied by $N_e$.
\end{example}

The common part in this example has rank one across $\pi_2$ and $\pi_3$ and unbounded rank across $\pi_1$, and it cancels in $H$.
So a slab count for $H$ on the star cannot be proved by bounding the slabs of the two components separately.
What is proved is an exact count of ranks over every field, a quantitative count that loses the factor $N_e$, a quantitative count without this loss for one family, and a lemma on a common space for the slabs.

\begin{proposition}\label{app:PK:prop2}
Over any field, let $R=\im x\cap\im a$.
Choose complements $X'$ of $R$ in $\im x$, $A'$ of $R$ in $\im a$, and $V_1''$ of $\im x+\im a$ in $V_1$, so that $V_1=R\oplus X'\oplus A'\oplus V_1''$, and let $(e_\alpha)$ be a basis of $V_1$ that is the union of bases of these four spaces.
Then
\[
\rank M(H)\ \le\ \sum_\alpha\rank S_\alpha\ \le\ 10\,\rank M(H).
\]
\end{proposition}

The upper bound charges each slab to the rank of $M(H)$.
The slabs in the directions of $X'$ and $A'$ are pure pieces of one component, and their total rank is at most twice the rank of $M(H)$.
The slabs in the directions of $R$ can involve both components.
For them we show that $\rank M(H)$ grows linearly with $\dim R$ times the rank of $y$, by exhibiting a block triangular submatrix of $M(H)$; the other component appears only below the diagonal, so it cannot cancel anything.

\begin{proof}
The lower bound holds because $M(H)=\sum_\alpha e_\alpha\otimes S_\alpha$ and rank is subadditive.

Write $n=\dim R$, $\rho_y=\rank y$ and $\rho_b=\rank b$.
By \eqref{eq:PK:starM}, $S_\alpha(\gamma\otimes\delta\otimes\varepsilon)=\varphi_\alpha(x\gamma)\,y(\delta\otimes\varepsilon)+\varphi_\alpha(a\delta)\,b(\gamma\otimes\varepsilon)$.
If $e_\alpha\in V_1''$, then $\varphi_\alpha$ vanishes on $\im x+\im a$ and $S_\alpha=0$.
If $e_\alpha\in X'$, then $\varphi_\alpha$ vanishes on $\im a=R\oplus A'$, so $S_\alpha=(\varphi_\alpha x)\otimes y$ has rank at most $\rho_y$.
Likewise the slabs for $e_\alpha\in A'$ have rank at most $\rho_b$, and those for $e_\alpha\in R$ have rank at most $\rho_y+\rho_b$.
So
\[
\sum_\alpha\rank S_\alpha\le\dim X'\,\rho_y+\dim A'\,\rho_b+n(\rho_y+\rho_b).
\]

(i) $\rank M(H)\ge\max(\dim X'\rho_y,\dim A'\rho_b)$.
Let $\pi$ be the projection of $V_1$ onto $X'$ along $R\oplus A'\oplus V_1''$.
Then $\pi a=0$, so $(\pi\otimes 1)M(H)=(\pi x)\otimes y$, where $\pi x$ maps $V_3$ onto $X'$.
Its rank is $\dim X'\cdot\rho_y$, and it is at most $\rank M(H)$.
The same argument with $A'$ gives the other bound.

(ii) $\rank M(H)\ge\frac{n-1}{2}\rho_y$, $\rank M(H)\ge\frac{n-1}{2}\rho_b$, and $\rank M(H)\ge\rank S_\alpha$ for every $\alpha$.
The last claim holds because $S_\alpha=(\varphi_\alpha\otimes 1)M(H)$.
Let $\pi_R$ be the projection onto $R$ along $X'\oplus A'\oplus V_1''$, let $V_4^0=\ker(\pi_Ra)$, and $Y^0=y(V_4^0\otimes V_e)$.
The maps $\pi_Rx$ and $\pi_Ra$ map onto $R$.
For a basis $e_1,\dots,e_n$ of $R$ choose $\gamma_k\in V_3$ and $\delta_k\in V_4$ with $\pi_Rx\gamma_k=e_k=\pi_Ra\delta_k$, and let $Y_k=y(\delta_k\otimes\cdot)$, a map $V_e\to V_2$.
Then $V_4=V_4^0\oplus\spn\{\delta_1,\dots,\delta_n\}$, so $\rho_y=\dim Y^0+g([n])$, where
\[
g(J)=\dim\Bigl(Y^0+\sum_{k\in J}\im Y_k\Bigr)-\dim Y^0\qquad(J\subseteq[n]).
\]
The function $g$ is monotone and submodular, with $g(\emptyset)=0$.
Adding the elements of $[n]$ one by one and comparing each increment with the increment of the same element added last gives $\sum_k\bigl(g([n])-g([n]\setminus\{k\})\bigr)\le g([n])$, that is, $\sum_kg([n]\setminus\{k\})\ge(n-1)g([n])$.
So some element can be removed at a cost of at most $g([n])/n$.
Repeating this on the remaining sets, which keeps the function monotone and submodular, we can order the basis so that
\[
g(\{j+1,\dots,n\})\ge\tfrac{n-j}{n}\,g([n])\qquad(0\le j\le n).
\]
Let $D_j=V_4^0\oplus\spn\{\delta_k:k>j\}$.
For $\delta\in D_j$ we have $\pi_Ra\delta\in\spn\{e_k:k>j\}$, and by \eqref{eq:PK:starM}
\[
(\pi_R\otimes 1)M(H)(\gamma_j\otimes\delta\otimes\varepsilon)=e_j\otimes y(\delta\otimes\varepsilon)+\pi_Ra\delta\otimes b(\gamma_j\otimes\varepsilon).
\]
The vectors $\gamma_j$ are linearly independent, since their images $e_j$ are, so the subspaces $\gamma_j\otimes D_j\otimes V_e$, $j\le n$, are independent.
On their sum, the map $(\pi_R\otimes 1)M(H)$ is block lower triangular with respect to the decomposition $R\otimes V_2=\bigoplus_je_j\otimes V_2$.
Its diagonal blocks are the restrictions $y|_{D_j\otimes V_e}$, whose ranks are
\[
\dim\bigl(y(D_j\otimes V_e)\bigr)=\dim Y^0+g(\{j+1,\dots,n\})\ge\tfrac{n-j}{n}\bigl(\dim Y^0+g([n])\bigr)=\tfrac{n-j}{n}\rho_y .
\]
The rank of a block triangular matrix is at least the sum of the ranks of its diagonal blocks, so
\[
\rank M(H)\ge\sum_{j=1}^n\tfrac{n-j}{n}\rho_y=\tfrac{n-1}{2}\rho_y .
\]
Exchanging the roles of the two components, that is, of the cells $3$ and $4$, gives the bound with $\rho_b$.

(iii) By (i), $\dim X'\rho_y+\dim A'\rho_b\le 2\rank M(H)$.
If $n\ge 2$, (ii) gives $n(\rho_y+\rho_b)\le\frac{4n}{n-1}\rank M(H)\le 8\rank M(H)$.
If $n=1$, the slab for the single basis vector of $R$ has rank at most $\rank M(H)$ by (ii), and if $n=0$ there is no such slab.
In all cases the slab count is at most $10\rank M(H)$.
\end{proof}

The bound for $\rho_y$ in (ii) does not involve $b$ at all, so no cancellation between the two components can defeat it; in \cref{app:PK:ex1} we have $n=1$.
The proposition is a statement about ranks over a field.
It is the limit of a slab count as the threshold tends to zero, linear in the rank of $H$ across the processed cut and without the factor $N_e$ that \cref{app:PK:lem14,app:PK:lem15} lose on the star.
No regularity statement for the star follows from it, see \cref{app:PK:rem8}.

From now on the spaces carry inner products again.
The next proposition is a quantitative count for an arbitrary $H$ of the form above, obtained by cutting the star along a basis of $V_e$ into tensors on four cells; it loses the factor $N_e$ in the count and $\sqrt{N_e}$ in the threshold.

\begin{proposition}\label{app:PK:prop3}
Let $(\psi_t)$ be an orthonormal basis of $V_1$ given by \cref{app:PK:lem10} for $X=xx^*$ and $A=aa^*$.
For every $\theta_0>0$,
\[
\sum_tg^H_{2\sqrt{N_e}\,\theta_0}(\psi_t)\le N_e\bigl(24\,r^H(\theta_0)+4\bigr).
\]
\end{proposition}

\begin{proof}
Let $(\varepsilon_c)$ be an orthonormal basis of $V_e$.
For each $c$ let $H_c$ be the tensor on the four cells $1,2,3,4$ of the form of \cref{sec:app:PK:toy} with the same $x$ and $a$ and with $y$ and $b$ replaced by the maps $y(\cdot\otimes\varepsilon_c)\colon V_4\to V_2$ and $b(\cdot\otimes\varepsilon_c)\colon V_3\to V_2$.
Its matrix $M(H_c)$ is the restriction of $M(H)$ to $V_3\otimes V_4\otimes\varepsilon_c$, so $r^{H_c}(\theta_0)\le r^H(\theta_0)$ by \cref{app:PK:lem6}(ii).
The basis $(\psi_t)$ depends only on $x$ and $a$, so \cref{app:PK:thm5} applies to it for every $c$ and gives
\[
\sum_tg^{H_c}_{2\theta_0}(\psi_t)\le 24\,r^{H_c}(\theta_0)+4\le 24\,r^H(\theta_0)+4 .
\]
The slab $S^H_\psi$ restricted to $V_3\otimes V_4\otimes\varepsilon_c$ is the slab of $H_c$ at $\psi$.
The domain $V_3\otimes V_4\otimes V_e$ is the orthogonal sum of these $N_e$ subspaces, so \cref{app:PK:lem6}(v) gives $g^H_{2\sqrt{N_e}\theta_0}(\psi)\le\sum_cg^{H_c}_{2\theta_0}(\psi)$.
Summing over $t$ and $c$ proves the claim.
\end{proof}

For one family the factor $N_e$ can be avoided, and the bound holds in every orthonormal basis.
The proof counts traces instead of using triangular matrices.

\begin{proposition}\label{app:PK:prop4}
Let $V_1=V_3=V_4=\C^n$ with $n\ge 2$, let $x=a$ be the identity, and let $b=-y$.
So $H=\delta(u_1,u_3)\,y(u_2,u_4,u_e)-\delta(u_1,u_4)\,y(u_2,u_3,u_e)$, where $\delta(u,u')$ is one if $u=u'$ and zero otherwise.
Let $Y\colon\C^n\otimes V_e\to V_2$ be the matrix of $y$, and $m_t=\#\{i:\sigma_i(Y)>t\}$ for $t>0$.
Then:
\begin{enumerate}[label=(\roman*)]
\item $M(H)=(1\otimes Y)(1-\mathfrak s)$, where $\mathfrak s$ exchanges the two factors $\C^n$ of $V_3\otimes V_4$ and is the identity on $V_e$;
\item for every unit vector $\varphi\in V_1$, $S^H_\varphi(S^H_\varphi)^*=2\,Y(P_{\varphi^\perp}\otimes 1)Y^*$, and hence $g^H_{\sqrt2\,t}(\varphi)\le m_t$;
\item $r^H(t)\ge(n-2)m_t/3$.
\end{enumerate}
Consequently every orthonormal basis $(\psi_s)$ of $V_1$ satisfies, for every $t>0$,
\[
\sum_sg^H_{\sqrt2\,t}(\psi_s)\le n\,m_t\le\frac{3n}{n-2}\,r^H(t)\le 9\,r^H(t)\quad(n\ge 3),\qquad\sum_sg^H_t(\psi_s)\le 2\,r^H(t)\quad(n=2).
\]
\end{proposition}

\begin{proof}
(i) By \eqref{eq:PK:starM}, $M(H)(c\otimes d\otimes\varepsilon)=c\otimes Y(d\otimes\varepsilon)-d\otimes Y(c\otimes\varepsilon)$ for $c\in V_3$ and $d\in V_4$, and this is $(1\otimes Y)(c\otimes d\otimes\varepsilon-d\otimes c\otimes\varepsilon)$.

(ii) We have $S^H_\varphi=YK_\varphi$, where $K_\varphi\colon\C^n\otimes\C^n\otimes V_e\to\C^n\otimes V_e$ maps $c\otimes d\otimes\varepsilon$ to $\langle\varphi,c\rangle\,d\otimes\varepsilon-\langle\varphi,d\rangle\,c\otimes\varepsilon$.
Write $K_\varphi=K'-K''$ with these two terms.
Since $\norm\varphi=1$, $K'K'^*=K''K''^*=1$, and both $K'K''^*$ and $K''K'^*$ equal $\varphi\varphi^*\otimes 1$.
So $K_\varphi K_\varphi^*=2(1-\varphi\varphi^*)\otimes 1=2P_{\varphi^\perp}\otimes 1$, which gives the formula.
The eigenvalues of $Y(P_{\varphi^\perp}\otimes 1)Y^*$ are the squares of the singular values of $Y(P_{\varphi^\perp}\otimes 1)$, which are at most those of $Y$ by \cref{app:PK:lem6}(ii).
So $\sigma_i(S^H_\varphi)\le\sqrt2\,\sigma_i(Y)$ for all $i$.

(iii) Let $G=Y^*Y$ and $P_\wedge=(1-\mathfrak s)/2$, the projection onto the antisymmetric part.
By (i), $M(H)^*M(H)=(1-\mathfrak s)(1\otimes G)(1-\mathfrak s)=4P_\wedge(1\otimes G)P_\wedge$.
Let $\Pi$ be the projection onto the span of the right singular vectors of $Y$ with singular values greater than $t$, so that $\rank\Pi=m=m_t$, and let $s_0>t$ be the least of these singular values.
Then $G\ge s_0^2\Pi$, and so $M(H)^*M(H)\ge 4s_0^2Z$ with $Z=P_\wedge(1\otimes\Pi)P_\wedge$.
We have $0\le Z\le 1$ and $\rank Z\le nm$.
For a unit vector $f\in\C^n\otimes V_e$, a computation in coordinates gives $\tr\bigl(\mathfrak s(1\otimes ff^*)\bigr)=\norm f^2=1$: the exchange pairs the free index of the first factor with the first index of $f$.
Hence
\[
\tr Z=\tr\bigl(P_\wedge(1\otimes\Pi)\bigr)=\tfrac12\bigl(nm-m\bigr)=\tfrac{m(n-1)}{2}.
\]
If $k$ eigenvalues of $Z$ are at least $1/4$, then, since all eigenvalues lie in $[0,1]$ and at most $nm$ are nonzero, $m(n-1)/2\le k+(nm-k)/4$, which gives $k\ge m(n-2)/3$.
Ordered eigenvalues are monotone in the positive semidefinite order, so $M(H)^*M(H)$ has at least $k$ eigenvalues at least $s_0^2>t^2$, and $r^H(t)\ge k$.

For $n\ge 3$ the consequence follows from (ii) and (iii), since $3n/(n-2)\le 9$.
Let $n=2$ and let $\psi_1,\psi_2$ be an orthonormal basis of $\C^2$.
The range of $P_\wedge$ is $w_0\otimes V_e$ with $w_0=(\psi_1\otimes\psi_2-\psi_2\otimes\psi_1)/\sqrt2$, and on this range $M(H)^*M(H)$ acts as $2(G_{11}+G_{22})$, where $G_{cc}$ is the compression of $G$ to $\psi_c\otimes V_e$; on the orthogonal complement it vanishes.
By (ii), $S^H_{\psi_1}(S^H_{\psi_1})^*=2Y(\psi_2\psi_2^*\otimes 1)Y^*$, whose nonzero eigenvalues are those of $2G_{22}$.
Since $2G_{22}\le 2(G_{11}+G_{22})$, the slab at $\psi_1$ has at most $r^H(t)$ singular values above $t$, and the same holds for $\psi_2$.
\end{proof}

A quantitative count also needs a space of cell $2$ that carries the large part of a whole group of slabs, as \cref{app:PK:lem16} provides on four cells.
On the star such a space exists, of dimension linear in the largest count of the group and with no dependence on $N_e$.

\begin{lemma}\label{app:PK:lem17}
Let $\varphi_1,\dots,\varphi_q$ be unit vectors of $V_1$, let $\theta>0$, and let $g=\max_ag^H_\theta(\varphi_a)$, where the slab $S_a=S^H_{\varphi_a}$ is a map $V_3\otimes V_4\otimes V_e\to V_2$.
There is a subspace $B\subseteq V_2$ with $\dim B\le 6g$ and $\norm{(1-P_B)S_a}_{\mathrm{op}}\le\sqrt{26}\,\theta$ for all $a$.
\end{lemma}

\begin{proof}
Write $\xi_a=x^*\varphi_a\in V_3$ and $\alpha_a=a^*\varphi_a\in V_4$, and for $\delta\in V_4$ and $\gamma\in V_3$ let $y^\delta=y(\delta\otimes\cdot)$ and $b^\gamma=b(\gamma\otimes\cdot)$, maps $V_e\to V_2$.
By \eqref{eq:PK:starM},
\[
S_a(\gamma\otimes\delta\otimes\varepsilon)=\langle\xi_a,\gamma\rangle\,y^\delta\varepsilon+\langle\alpha_a,\delta\rangle\,b^\gamma\varepsilon .
\]
A restriction of a slab to a subspace of the form $W\otimes V_e$ has at most $g$ singular values above $\theta$, by \cref{app:PK:lem6}(ii).

Step 1.
Let $a_1$ maximize $s=\norm{\xi_a}$, let $\gamma_1$ be a unit vector with $\langle\xi_{a_1},\gamma_1\rangle=s$, and let $D=\{\delta:\langle\alpha_{a_1},\delta\rangle=0\}$.
On $\gamma_1\otimes D\otimes V_e$ the slab $S_{a_1}$ is $s\,y|_{D\otimes V_e}$, so this map has at most $g$ singular values above $\theta$; let $B_1$ be the span of the corresponding left singular vectors.
In the same way let $a_2$ maximize $t=\norm{\alpha_a}$, let $D'=\{\gamma:\langle\xi_{a_2},\gamma\rangle=0\}$, and let $B_2$ be the span of the left singular vectors of $t\,b|_{D'\otimes V_e}$ with singular values above $\theta$.
With $Q=1-P_{B_1+B_2}$ we get $\norm{Q\,s\,y|_{D\otimes V_e}}_{\mathrm{op}}\le\theta$ and $\norm{Q\,t\,b|_{D'\otimes V_e}}_{\mathrm{op}}\le\theta$.

Step 2.
If $D\ne V_4$, let $\delta_\circ$ be a unit vector orthogonal to $D$, and if $D'\ne V_3$, let $\gamma_\circ$ be a unit vector orthogonal to $D'$.
Let $a_3$ maximize $t'=\norm{\alpha_a|_D}$, the norm of the restriction of the form $\langle\alpha_a,\cdot\rangle$ to $D$, and let $\delta_3\in D$ be a unit vector with $\langle\alpha_{a_3},\delta_3\rangle=t'$.
On $\gamma_\circ\otimes\delta_3\otimes V_e$ the slab $S_{a_3}$ is $\langle\xi_{a_3},\gamma_\circ\rangle y^{\delta_3}+t'b^{\gamma_\circ}$.
Since $\delta_3\in D$ and $\abs{\langle\xi_{a_3},\gamma_\circ\rangle}\le s$, Step 1 gives $\norm{Q\langle\xi_{a_3},\gamma_\circ\rangle y^{\delta_3}}_{\mathrm{op}}\le\theta$.
By \cref{app:PK:lem6}(i) and (ii) the map $t'Qb^{\gamma_\circ}$ has at most $g$ singular values above $2\theta$; let $B_3$ be the span of the corresponding left singular vectors.
In the same way, with $s'=\max_a\norm{\xi_a|_{D'}}$, the map $s'Qy^{\delta_\circ}$ has at most $g$ singular values above $2\theta$, and $B_4$ is the span of the corresponding left singular vectors.

Step 3.
The corner blocks $C_a=\langle\xi_a,\gamma_\circ\rangle y^{\delta_\circ}+\langle\alpha_a,\delta_\circ\rangle b^{\gamma_\circ}$, the restrictions of the slabs to $\gamma_\circ\otimes\delta_\circ\otimes V_e$, lie in the span of $y^{\delta_\circ}$ and $b^{\gamma_\circ}$, of dimension at most two.
By \cref{app:PK:lem6}(vi) at most two of them generate all with coefficients of absolute value at most one, and each has at most $g$ singular values above $\theta$; let $B_5$ and $B_6$ be the spans of the corresponding left singular vectors.

Step 4.
Let $B=B_1+\dots+B_6$, so that $\dim B\le 6g$, and $P=1-P_B$.
Then $P=PQ$, and $P=P(1-P_{B_j})$ for every $j$.
We split the domain of $S_a$ into the four orthogonal pieces $D'\otimes D\otimes V_e$, $\gamma_\circ\otimes D\otimes V_e$, $D'\otimes\delta_\circ\otimes V_e$ and $\gamma_\circ\otimes\delta_\circ\otimes V_e$, omitting those that do not exist.
On the first piece $PS_a$ is the sum of $\gamma\otimes\delta\otimes\varepsilon\mapsto\langle\xi_a,\gamma\rangle Py^\delta\varepsilon$, of norm at most $s\cdot\theta/s=\theta$ by Step 1, and of the analogous map with $\alpha_a$ and $b$, also of norm at most $\theta$; so the norm is at most $2\theta$.
On the second piece the first map again has norm at most $\theta$, and the second is $\delta\otimes\varepsilon\mapsto\langle\alpha_a,\delta\rangle Pb^{\gamma_\circ}\varepsilon$ with $\norm{\alpha_a|_D}\le t'$ and $\norm{t'Pb^{\gamma_\circ}}_{\mathrm{op}}=\norm{P(1-P_{B_3})t'Qb^{\gamma_\circ}}_{\mathrm{op}}\le 2\theta$; so the norm is at most $3\theta$.
The third piece is symmetric, with $B_4$, and gives at most $3\theta$.
On the fourth piece $PC_a$ is a combination, with coefficients of absolute value at most one, of two maps $PC$ with $\norm{PC}_{\mathrm{op}}\le\theta$, so its norm is at most $2\theta$.
By \cref{app:PK:lem6}(v), $\norm{PS_a}_{\mathrm{op}}^2\le(4+9+9+4)\theta^2=26\theta^2$.
\end{proof}

\begin{remark}\label{app:PK:rem8}
The results of this part are not a quantitative bound for every star on five cells, and no regularity statement for the star follows from them.
\Cref{app:PK:prop2} counts ranks, while the correction of \cref{app:PK:thm7} needs a count of singular values above a threshold.
The threshold may grow by a factor polynomial in the dimensions, but the count must not depend on $N_e$.
The rank count does not give this.
Its proof uses that the rank of a block triangular matrix is at least the sum of the ranks of its diagonal blocks, and the corresponding statement for the number of singular values above a threshold is false: for large $K$ the matrix with rows $(1,0)$ and $(K,1)$ has singular values close to $K$ and to $1/K$.
In part (ii) of that proof the blocks below the diagonal are the pieces $\pi_Ra\delta\otimes b(\gamma_j\otimes\cdot)$ of the other component, which are the large quantities that regularity has to control.
For the three pairings this was avoided in \cref{app:PK:lem11} by restricting cell $4$ to the common kernel of $p$ linear forms, at the cost of $p$ singular values for each slab; on the star the same restriction costs $p\min(N_e,N_2)$.
\Cref{app:PK:prop3} has the factor $N_e$, and \cref{app:PK:prop4} avoids it only for one family.
A count $\sum_ag^H_{C\theta}(\psi_a)\le C\,r^H(\theta)$, up to logarithmic factors, for some orthonormal basis $(\psi_a)$ of $V_1$, with an absolute constant $C$ and no dependence on $N_e$, is open, already for $r_2=r_3=1$.
It is the missing ingredient for an analogue of \cref{app:PK:thm7} on the star, where \cref{app:PK:lem17} would take the place of \cref{app:PK:lem16}.
One statement that would give it is the following inequality, which is neither proved nor refuted: for the first $p$ vectors $\psi_1,\dots,\psi_p$ of a basis of \cref{app:PK:lem10} for $xx^*$ and $aa^*$, the matrix obtained by stacking the slabs $S^H_{\psi_1},\dots,S^H_{\psi_p}$ has at least $c\sum_{s\le p}g^H_{C\theta}(\psi_s)-Cp^2$ singular values above $\theta$, with absolute constants $c$ and $C$.
\end{remark}

\section{Packing, mixed exponents and coherent proofs: complete proofs}\label{sec:app:PL}

This appendix proves the statements on the transfer over a fixed finite field that \cref{sec:src:19.3,sec:src:21.10} refer to.
\Cref{src:19.3:rem1} describes a variant of \cref{src:19.5} in which the values of all gates of a circuit, or of all vertices of a branching program, are packed into one table.
It quotes an endpoint in characteristic two with $D=72$ native groups, and it mentions a statement with three branches.
\Cref{sec:src:21.10} describes a formulation of the transfer in which the existence of honest witnesses is kept apart from their verification, and it names, without proof, a theorem on the proof resources of packed branching programs.
Here we give the constructions, the theorem and all proofs.

The logic is the one of \cref{src:19.5}.
Suppose that the universal family $U_N$ of \cref{src:19.4} has ordinary circuits of size $N^\kappa$ for all large $N$.
Then the tables that describe an honest computation have small circuits, and a nondeterministic algorithm can guess them.
If a fast sound verifier accepts these guesses, then unsatisfiability can be decided faster than by exhaustive search, and the theorem of \cite{CGGM26} quoted in \cref{src:19.4} gives the lower bound $\NE\not\subseteq\SIZE[2^n/(2n)]$.
The new points are quantitative and logical.
Packing all values into one table removes the factor $M$ that a separate check of every gate costs, but it exposes the selector labels to the exponent of the verifier.
For branching programs the packed table yields one identity whose vanishing proves unsatisfiability.
For circuits the packed obligations contain two coefficientwise products, which no ordinary identity test checks directly.
The honest tables exist under the bound on $U_N$, but nothing guarantees that a given verifier accepts them.
This last point is the reason why the theorem on proof resources has a third branch.

The unit is organized as follows.
The rest of this subsection fixes conventions and states the results of \cite{CGGM26} that we import.
\Cref{app:PL:packing} gives the exact packing.
\Cref{sec:app:PL:residual} constructs the literal operations on packed tables, the residual of a branching program and the obligations of a Boolean circuit.
\Cref{sec:app:PL:verifier} describes and analyses one sound verifier, which extracts coefficients by truncated substitutions and searches for algebraic derivations of bounded weight.
\Cref{sec:app:PL:transfer} proves the transfer, including the conversion to formulas that is needed when only branching programs can be verified (\cref{app:PL:formulas}).
\Cref{app:PL:mixed} contains the accounts of the mixed exponents and the endpoint in characteristic two.
\Cref{sec:app:PL:resources} proves the theorem on proof resources, \cref{app:PL:coherent}.
The last subsection, \cref{sec:app:PL:coherent-data}, returns to the direct route for Boolean circuits of \cref{src:19.5} and proves what the main text says about honest data under the bound on $U_N$: coherent linear links, tables of mask prefixes in one extended independent basis, and witness data on dyadic supports off the diagonal.
It also proves that a checker which had to accept every honest representation would already solve set-multilinear identity testing.

None of the results is an unconditional lower bound.
The honest constructions hold under the eventual bound on $U_N$.
The transfers are implications whose premises are not established here.
The theorem on proof resources is a disjunction with three branches, and it does not decide which branch holds.

\subsection{Conventions and imported results}\label{sec:app:PL:conventions}

Throughout, $\F$ is a fixed finite field with $q$ elements.
An ordinary circuit is an arithmetic circuit over $\F$ with gates for addition, subtraction and multiplication and with constants from $\F$; it has no divisions, and there is no restriction on the degrees of its gates or on sharing.
Its size is the number of gates.
Its encoding length counts all bits of its description, including the indices of gates and variables.
We write $\operatorname{asize}_{\F}(P)$ for the smallest size of an ordinary circuit for a polynomial $P$.
The family $U_N$ is the universal family of \cite{CGGM26} used in \cref{src:19.4}.
It has $10N+1$ variables, it lies in $\VNP$ over $\F$, and it depends only on the characteristic of $\F$.
For a fixed $\kappa\ge1$, the eventual bound is the statement that $\operatorname{asize}_{\F}(U_N)\le N^\kappa$ for all sufficiently large $N$.
Every bound of the form $N^\kappa$ below refers to this one family.
We call the conclusion $\NE\not\subseteq\SIZE[2^n/(2n)]$ the Boolean alternative, as in \cref{sec:src:19.3}.

Tables are described by set-multilinear polynomials.
Let $\Omega_1,\dots,\Omega_D$ be finite label sets, which we call native groups, and put $\Omega=\Omega_1\times\dots\times\Omega_D$.
For every $j$ and every label $u\in\Omega_j$ there is one native variable $X_{j,u}$.
A table is a function $f:\Omega\to\F$, and its table polynomial is
\begin{equation}\label{eq:PL:table}
P_f=\sum_{\alpha\in\Omega}f(\alpha)\prod_{j=1}^{D}X_{j,\alpha_j}.
\end{equation}
Different labels $\alpha$ give different monomials, so $f$ is the list of coefficients of $P_f$.
The coefficient at $\alpha$ is obtained by substituting, in every group $j$, the value one for $X_{j,\alpha_j}$ and zero for the other variables of the group; we call this a one-hot substitution.
This is extraction of a coefficient of a set-multilinear polynomial.
It is not evaluation of an arbitrary polynomial at a point of $\F^{T}$, and two table polynomials are equal exactly when their tables agree at every label.
For two tables $f,g$ on $\Omega$, $f\circ g$ is their coefficientwise product, and $J$ is the table that is one everywhere, as in \cref{sec:src:19.2}.
A monomial in the native variables has a type, the set of groups from which it contains variables.
For an arbitrary polynomial $P$ in the native variables, $\pi(P)$ denotes its full set-multilinear component, the sum of its terms whose monomials contain exactly one variable from each group.
By \cref{src:5.13}, a circuit of size $s$ yields a syntactically set-multilinear circuit for $\pi(P)$ of size $O(3^Ds)$; we call this type extraction.
A table polynomial satisfies $\pi(P_f)=P_f$.

A branching program in this appendix is an acyclic deterministic branching program on $n$ Boolean inputs.
It has a start vertex, accepting and rejecting terminals, and nonterminal vertices.
A nonterminal vertex either tests one input bit and has two successors, one for each value of the bit, or it is unconditional and has one successor.
Its size is the number of its vertices.
For a vertex $g$ and an input $a\in\{0,1\}^n$, the suffix value $v_g(a)$ is one if the path that starts at $g$ and follows $a$ ends in an accepting terminal, and zero otherwise.
The program is unsatisfiable if $v_r(a)=0$ for its start vertex $r$ and every $a$.
Boolean circuits are over AND and NOT gates, unless we say otherwise; other gates with two inputs can be rewritten with constant overhead.

A verifier for identities receives a circuit and possibly proof data.
It is an accepting-zero verifier if it accepts only circuits that compute the zero polynomial; such a verifier is also called sound.
Soundness must hold for every input and every choice of proof data, including guesses chosen by an adversary.
A sound verifier may fail to accept some circuits that do compute zero.
Whether it accepts a particular true identity, for some choice of proof data, is the separate question of completeness on that identity.

We import five results of \cite{CGGM26}.
Two of them are \cref{src:19.4}: Lemma 6.2, which gives ordinary circuits for assignment polynomials under the eventual bound, and Theorem 7.1, which turns a fast nondeterministic algorithm for unsatisfiability of circuits of size $2^{\rho n}$ into the Boolean alternative.
The other three concern partition polynomials, formulas, and the conversion of formulas into branching programs, and we state them in the form in which they are used here.

Partition polynomials are sums over Boolean assignments of products of table entries.
Let $y=(y_1,\dots,y_r)$ be Boolean variables, which we call summation variables.
Let $S_1,\dots,S_m\subseteq[r]$ be sets whose union is $[r]$, and for each $i$ let $A_i$ be a table indexed by $\{0,1\}^{S_i}$ whose entries are native variables or constants of $\F$.
The sets may overlap and may have different sizes.
The partition polynomial of these tables is
\begin{equation}\label{eq:PL:partition}
\sum_{y\in\{0,1\}^r}\ \prod_{i=1}^{m}A_i\bigl[y|_{S_i}\bigr],
\end{equation}
where $y|_{S_i}$ is the restriction of $y$ to the coordinates in $S_i$.
The tables have $E=\sum_i2^{\abs{S_i}}$ entries in total.

\begin{theorem}[{\cite[Corollary 4.6]{CGGM26}}]\label{app:PL:imp1}
Let a partition polynomial have $r$ summation variables and tables with $E$ entries in total, some of which may be fixed to constants of $\F$, and let $N\ge 2(r+E)$.
Then its circuit size over $\F$ is at most the circuit size of $U_N$ over $\F$ times a factor $\log^{O(1)}N$.
Consequently, under the eventual bound with exponent $\kappa$, the partition polynomial has an ordinary circuit over $\F$ of size $N^\kappa\log^{O(1)}N$ for $N=2(r+E)$, for all sufficiently large $r+E$.
\end{theorem}

The second import says that, under the same bound on $U_N$, small Boolean circuits have small formulas.

\begin{theorem}[{\cite[Lemma 6.6]{CGGM26}}]\label{app:PL:imp2}
Fix $\F$ and $\kappa\ge1$, and assume the eventual bound $\operatorname{asize}_{\F}(U_N)\le N^\kappa$.
For every constant $\zeta>0$ there is a constant $\eta=\eta(\F,\kappa,\zeta)>0$ such that, for all sufficiently large $n$, every Boolean circuit with $n$ inputs and size at most $2^{\eta n}$ has an equivalent Boolean formula of size at most $2^{\zeta n}$.
\end{theorem}

The proof in \cite{CGGM26} chooses an integer $\ell$ with $c_0(\F,\kappa)\log(2\ell)/\ell\le\zeta/2$, for a constant $c_0(\F,\kappa)$ of that proof, and takes $\eta=1/(8\ell)$.
It uses the bound on $U_N$ to obtain small ordinary circuits for balanced assignment polynomials on $\ell$ groups, reduces their depth at bounded degree, simulates the field operations by Boolean circuits of constant depth, and unfolds the resulting circuit of depth at most $\zeta n$ into a formula.
We use only the statement.

The third import is the standard conversion of formulas into branching programs, which \cite{CGGM26} also uses.

\begin{theorem}[{\cite[Lemma 2.6]{CGGM26}}]\label{app:PL:imp3}
A Boolean formula of size $S$ over AND, OR and NOT is computed by a deterministic branching program with $O(S)$ vertices, which can be constructed in time polynomial in $S$.
\end{theorem}

For completeness we recall the construction.
For a formula $\phi$, build by induction a program with one start vertex and two exits, one reached exactly when $\phi$ is true and one reached exactly when it is false.
A literal is one vertex that tests its variable.
For $\neg\phi$ exchange the two exits.
For $\phi\wedge\psi$ connect the true exit of the program for $\phi$ to the start of the program for $\psi$ and merge the two false exits; for $\phi\vee\psi$ do the same with the roles of the exits exchanged.
The number of tests is the number of leaves of the formula, and the two exits become the terminals.

\subsection{The exact packing}\label{app:PL:packing}

In \cref{src:19.5} every gate of a circuit has its own table, and the honest tables of different gates are chosen separately.
The packed trace puts the values of all gates, or of all vertices of a branching program, into one table.
The label of the row is an extra index, and we place its bits in the first native group, so that the degree does not grow.
Under the eventual bound on $U_N$ this one table has a small ordinary circuit.
So the honest data come from one circuit and fit together by construction, and we do not have to assume that separately chosen small descriptions are compatible.
The price is that the selector labels enlarge the first group, and the second result of this subsection computes the best possible number of native variables.

Let $C$ be a Boolean circuit or a branching program with $n$ input bits and $M$ rows.
The rows are the gates of the circuit, including its input gates, or the vertices of the program, including its terminals.
If the output of a circuit is an input gate, we add two gates so that the output is an internal gate; this changes $M$ by a constant.
Put
\[
h=\ceil{\log_2\max(2,M)},\qquad L=2^h,
\]
and label the rows by distinct elements of $[L]$, which we identify with $\{0,1\}^h$.
A label that names no row is invalid, and it stands for a row that is zero.
For a valid label $g$ and an input $a\in\{0,1\}^n$, let $v_g(a)$ be the value of the gate $g$ on $a$, or the suffix value of the vertex $g$; for an invalid label put $v_g(a)=0$.

Partition the input bits into $D\ge2$ sets,
\[
I_1\sqcup I_2\sqcup\dots\sqcup I_D=[n].
\]
The sets may be empty and may have different sizes.
The first native group has the labels $(g,u)$ with $g\in[L]$ and $u\in\{0,1\}^{I_1}$, and the group $j\ge2$ has the labels $u\in\{0,1\}^{I_j}$.
We write the native variables as
\[
Z_{g,u}\quad(g\in[L],\ u\in\{0,1\}^{I_1}),\qquad X_{j,u}\quad(2\le j\le D,\ u\in\{0,1\}^{I_j}).
\]
Their number is
\begin{equation}\label{eq:PL:T}
T=L\,2^{\abs{I_1}}+\sum_{j=2}^{D}2^{\abs{I_j}} .
\end{equation}
The packed trace of $C$ is
\begin{equation}\label{eq:PL:trace}
\mathcal{T}_C(Z,X)=\sum_{g\in[L]}\ \sum_{a\in\{0,1\}^n}v_g(a)\,Z_{g,a|I_1}\prod_{j=2}^{D}X_{j,a|I_j},
\end{equation}
where $a|I_j$ is the restriction of $a$ to the bits in $I_j$.
It is the table polynomial, in the sense of \eqref{eq:PL:table}, of the table $(g,a)\mapsto v_g(a)$.
Each pair $(g,a)$ gives one monomial, different pairs give different monomials, and every monomial contains one variable of each group.
So $\mathcal{T}_C$ is set-multilinear, and it has degree $D$ unless it is zero.
The selector $g$ is part of the first group and is not an additional factor.

For example, let $C$ be the circuit with $n=2$ inputs and the three gates $x_1$, $x_2$ and $x_1\wedge x_2$, the last of which is the output.
Then $M=3$, $h=2$ and $L=4$.
With $D=2$, $I_1=\{1\}$ and $I_2=\{2\}$ there are $4\cdot2+2=10$ native variables, and the row of the gate $x_1\wedge x_2$, say with label $g$, contributes the single monomial $Z_{g,1}X_{2,1}$.

The first result says that this table has a small ordinary circuit under the eventual bound, with no assumption on the shape of $C$.

\begin{theorem}\label{app:PL:thm1}
Assume the eventual bound $\operatorname{asize}_{\F}(U_N)\le N^\kappa$ for a fixed $\kappa\ge1$.
Then every packed trace \eqref{eq:PL:trace} has an ordinary circuit over $\F$ of size
\begin{equation}\label{eq:PL:trace-size}
(T+M+n)^\kappa\log^{O(1)}(T+M+n).
\end{equation}
The same holds if any specified set of rows is replaced by zero.
The index of the universal family that is used is $N=O(T+M+n)$, and only the projection depends on $C$; the family $U_N$ is the same for all inputs.
\end{theorem}

The idea is to write the trace as a partition polynomial for one Boolean predicate.
The predicate $R(a,g)=v_g(a)$ has a Boolean circuit of size $O(M+n)$.
The Tseitin encoding of this circuit has exactly one satisfying extension for each pair $(a,g)$ with $R(a,g)=1$ and none otherwise, so the sum over all extensions produces each coefficient exactly once, and \cref{app:PL:imp1} applies.
The uniqueness of the extension matters in small characteristic, as explained after the proof.

\begin{proof}
Step 1: one Boolean circuit for all values.
For a Boolean circuit, its own gates compute all the values $v_g(a)$ with $O(M+n)$ gates.
For a branching program we evaluate the vertices in reverse topological order.
At an accepting terminal the value is the constant one, at a rejecting terminal it is zero, and at an unconditional vertex it is the value of the successor.
At a vertex that tests the bit $a_i$ and has the successors $g_0$ and $g_1$ we compute
\[
v_g(a)=\bigl(\neg a_i\wedge v_{g_0}(a)\bigr)\vee\bigl(a_i\wedge v_{g_1}(a)\bigr).
\]
Each vertex adds a constant number of gates, so all suffix values together cost $O(M+n)$ gates.

Step 2: selection of one row.
A binary tree of multiplexers with $L$ leaves selects $v_g(a)$ from the $h$ bits of $g$.
It has fewer than $L$ internal multiplexers, each of constant size, and the control bit of each level is shared by the multiplexers of that level.
Since $L\le2\max(2,M)$, this costs $O(M)$ gates, and the encoding has $O(M\log(M+n))$ bits.
The leaves of invalid labels, and of rows that are to be replaced by zero, receive the constant zero.
So the predicate $R(a,g)=v_g(a)$ has a Boolean circuit $B_R$ of size $O(M+n)$, with inputs $a$ and $g$.

Step 3: the trace as a partition polynomial.
For every gate $v$ of $B_R$ introduce a Boolean variable $w_v$.
For every gate write the constant number of clauses, each on at most three variables, which together say that $w_v$ equals the output of the gate on the values of its inputs, and add the clause that says that the variable of the output gate is one.
For fixed $(a,g)$ the clauses force every $w_v$ to the value of its gate, so they have exactly one satisfying assignment $w$ if $R(a,g)=1$ and none if $R(a,g)=0$.
The summation variables are the $n$ bits of $a$, the $h$ bits of $g$ and the variables $w_v$; there are $n+h+O(M+n)$ of them.
We use the following tables.
The table of the first group is indexed by the bits of $g$ and the bits in $I_1$, and its entry at $(g,u)$ is the variable $Z_{g,u}$.
For $j\ge2$, the table of group $j$ is indexed by the bits in $I_j$, and its entry at $u$ is $X_{j,u}$.
For every clause there is a table indexed by the variables of the clause, with entry one where the clause is satisfied and zero where it is not.
The scopes of these tables cover all summation variables, and the tables have $T+O(M+n)$ entries in total.
The partition polynomial \eqref{eq:PL:partition} of these tables is
\[
\sum_{a,g}Z_{g,a|I_1}\prod_{j=2}^{D}X_{j,a|I_j}\cdot\#\{w:\ \text{all clauses hold at }(a,g,w)\}
=\sum_{a,g}R(a,g)\,Z_{g,a|I_1}\prod_{j=2}^{D}X_{j,a|I_j},
\]
because the number of satisfying $w$ is $R(a,g)\in\{0,1\}$, read in $\F$ as $0$ or $1$.
The right side is $\mathcal{T}_C$, coefficient by coefficient.

Step 4: the circuit.
\Cref{app:PL:imp1} with $N=2(r+E)=O(T+M+n)$ gives an ordinary circuit of size $N^\kappa\log^{O(1)}N$, which is \eqref{eq:PL:trace-size}.
The finitely many inputs below the threshold of the eventual bound only affect the constant.
Rows that are to be replaced by zero were handled in Step 2.
\end{proof}

The proof uses no balance between the groups.
The balanced form of \cite[Lemma 6.2]{CGGM26} could be used only after padding all groups to one width, and then every padding bit must be forced to zero by a clause.
A padding bit that is left free doubles the number of satisfying extensions of every pair $(a,g)$.
This multiplies every coefficient by a power of two, which is zero in characteristic two.
The form with arbitrary tables avoids this.

The second result chooses the partition of the input bits.
The selector bits lie in the first group by convention, so this group has at least $L$ labels; the best one can do is to give the first group fewer input bits.

\begin{proposition}\label{app:PL:prop1}
The input bits can be partitioned so that
\begin{equation}\label{eq:PL:alphabet}
T=\Theta_D\Bigl(\max\bigl\{M,(2^nM)^{1/D}\bigr\}\Bigr).
\end{equation}
This order of growth is optimal, up to factors that depend only on $D$, among all partitions in which all selector bits lie in the first group.
The partition can be constructed in $O(n+D)$ elementary operations.
\end{proposition}

\begin{proof}
Put $w=\max\bigl(h,\ceil{(n+h)/D}\bigr)$.
Choose nonnegative integers $\ell_1,\dots,\ell_D$ with sum $n$ such that $\ell_1\le w-h$ and $\ell_j\le w$ for $j\ge2$.
Such a choice exists because the total capacity is $(w-h)+(D-1)w=Dw-h\ge n$, by the choice of $w$.
Assign $\ell_j$ of the input bits to $I_j$.
The first group then has $L2^{\ell_1}=2^{h+\ell_1}\le2^w$ labels, and every other group has $2^{\ell_j}\le2^w$ labels.
So $T\le D2^w$.
Now $2^h=L$ and $2^{\ceil{(n+h)/D}}\le2(L2^n)^{1/D}$, so $T\le2D\max\{L,(L2^n)^{1/D}\}$.

For the lower bound take any partition with the selector bits in the first group.
The first group alone has at least $L$ labels, so $T\ge L$.
The product of the sizes of the $D$ groups is $L2^n$, and the inequality between the arithmetic and the geometric mean gives $T\ge D(L2^n)^{1/D}$.
Since $M\le L\le2\max(2,M)$, the two bounds prove \eqref{eq:PL:alphabet} and its optimality.
The numbers $\ell_j$ can be filled greedily, which takes $O(n+D)$ operations.
An empty set $I_j$ gives a group with one label and causes no difficulty.
\end{proof}

\begin{remark}\label{app:PL:rem1}
The two terms in \eqref{eq:PL:alphabet} describe two regimes.
If $M\le2^{\lambda n}$ with a constant $\lambda<1/(D-1)$, then $h\le(n+h)/D$ for large $n$, all groups can be balanced at about $(n+\log_2M)/D$ bits, and $T\le2^{(1+\lambda)n/D+O_D(1)}$.
For larger $M$ the selector group is the largest group that cannot be avoided, and $T=\Theta_D(M)$.
The entropy of the selector is paid in \eqref{eq:PL:alphabet}; it has not disappeared.
In both regimes, if $M\le2^{\rho n}$ then the partition of \cref{app:PL:prop1} satisfies
\begin{equation}\label{eq:PL:logT}
\log_2T\le n\max\Bigl\{\rho,\frac{1+\rho}{D}\Bigr\}+O_D(1),
\end{equation}
because $h\le\rho n+1$ and $\log_2T\le\log_2D+w$.
Every partition also has $T\ge D(L2^n)^{1/D}\ge2^{n/D}$ and $T\ge L\ge M$.
So $n\le D\log_2T$ and $T+M+n=O_D(T)$, and the bound \eqref{eq:PL:trace-size} becomes $T^\kappa\log^{O(1)}T$.
\end{remark}

\subsection{The residual of a branching program and the obligations of a circuit}\label{sec:app:PL:residual}

A verifier receives a guessed circuit for the packed trace and can trust nothing about it: its degree, its coefficients and their values may all be wrong.
We need operations that act on any such guess and produce the tables between which a correct trace satisfies known relations.
The operations below keep only the set-multilinear part, delete rows, move every row to the rows that use it, and restrict one input bit.
Each of them substitutes for every native variable zero, the variable itself, or a sum of variables of the same group.
So they act on coefficients in a way we can write down, and they commute with type extraction.
With these operations the recurrence of a branching program becomes one ordinary identity, which we call its residual.
The gate equations of a Boolean circuit become one linear identity and two coefficientwise annihilations, as in \cref{src:19.3}.

Fix the native groups of \cref{app:PL:packing}, with $T$ native variables, and let $Q$ be an ordinary circuit of size $s$ in these variables.
We use the following maps.
\begin{enumerate}[label=(\alph*)]
\item Type extraction $Q\mapsto\pi(Q)$, as in \cref{sec:app:PL:conventions}. By \cref{src:5.13} it costs $O(3^D(s+T+1))$ gates, and it needs no bound on the degrees of the gates of $Q$.
\item For a set $A\subseteq[L]$ of labels, the row mask $E_A$ substitutes zero for every variable $Z_{g,u}$ with $g\notin A$ and leaves all other variables unchanged.
\item For a set $A\subseteq[L]$, the all-one table on the rows $A$ is the polynomial
\begin{equation}\label{eq:PL:JA}
J_A=\Bigl(\sum_{g\in A}\ \sum_{u\in\{0,1\}^{I_1}}Z_{g,u}\Bigr)\prod_{j=2}^{D}\Bigl(\sum_{u\in\{0,1\}^{I_j}}X_{j,u}\Bigr),
\end{equation}
which has a circuit of size $O(T+D)$.
\item For a partial map $p:A\to[L]$ with $A\subseteq[L]$, the parent pullback $L_p$ is the simultaneous substitution
\begin{equation}\label{eq:PL:pullback}
Z_{h,u}\longmapsto\sum_{g\in A:\ p(g)=h}Z_{g,u},\qquad X_{j,u}\longmapsto X_{j,u}.
\end{equation}
A variable $Z_{h,u}$ whose label $h$ is not a value of $p$ is replaced by zero.
\item For an input bit $i$ and a value $b\in\{0,1\}$, the input mask $m_{i,b}$ substitutes zero for every variable of the group that contains the bit $i$ whose label $u$ has $u_i\ne b$; in the first group this applies to $Z_{g,u}$ for every $g$.
\end{enumerate}

\begin{lemma}\label{app:PL:lem1}
\begin{enumerate}[label=(\roman*)]
\item Each of the maps $E_A$, $L_p$ and $m_{i,b}$ commutes with type extraction: $\pi(E_AQ)=E_A\pi(Q)$, and similarly for the other two.
\item Let $P$ be a table polynomial with table $P[g,a]$, where $g\in[L]$ and $a\in\{0,1\}^n$. Then $E_AP$ has the table $\mathbf{1}[g\in A]\,P[g,a]$, the pullback $L_pP$ has the table equal to $P[p(g),a]$ if $g\in A$ and to zero otherwise, and $m_{i,b}P$ has the table $\mathbf{1}[a_i=b]\,P[g,a]$. The polynomial $J_A$ is the table polynomial of $\mathbf{1}[g\in A]$.
\item The maps $L_p$ and $m_{i,b}$ commute, and so do $E_A$ and $m_{i,b}$. A row mask need not commute with a parent pullback, and whenever both are used we fix their order.
\item The descriptions of $E_A$ and of $m_{i,b}$ have at most $T$ entries, and $L_p$ has $\abs{A}\,2^{\abs{I_1}}\le T$ nonzero incidences. Applied to a circuit of size $s$, each map gives a circuit of size $O(s+T)$, and all $2n$ input masks together cost $O(nT)$.
\end{enumerate}
\end{lemma}

\begin{proof}
For (i), each of the three maps replaces a variable of group $j$ by zero, by itself or by a sum of variables of group $j$.
So it sends a monomial to zero or to a sum of monomials with the same number of variables from every group.
A monomial of full type goes to a combination of monomials of full type, and any other monomial goes to a combination of monomials that are not of full type.
Hence the component of full type of the image is the image of the component of full type.

For (ii), take the monomial $Z_{h,u}\prod_{j\ge2}X_{j,u_j}$ of $P$ that belongs to $(h,a)$.
Under $L_p$ it becomes $\sum_{g\in A:\,p(g)=h}Z_{g,u}\prod_{j\ge2}X_{j,u_j}$.
At a target $(g,a)$ with $g\in A$ exactly one source contributes, namely $h=p(g)$, and it contributes once.
This remains true when many vertices have the same parent, because their selector variables are different, so no coefficient is added twice at a fixed $(g,a)$.
A target with $g\notin A$ receives nothing.
The statements on $E_A$ and $m_{i,b}$ follow because they delete monomials according to $g$ and according to the bit $a_i$, and the statement on $J_A$ follows by expanding \eqref{eq:PL:JA}.

For (iii), $L_p$ changes only the row label and keeps $u$, while $m_{i,b}$ decides by $u$ alone.
If the bit $i$ lies in $I_1$, both orders send $Z_{h,u}$ to $\mathbf{1}[u_i=b]\sum_{p(g)=h}Z_{g,u}$; if it lies in another group, the two maps act on different variables.
The masks $E_A$ and $m_{i,b}$ both replace variables by zero or by themselves, so they commute.
A row mask after a pullback restricts the targets, and a row mask before a pullback restricts the sources; for instance $E_{\{h\}}L_pP$ is zero at every target $g\ne h$, while $L_pE_{\{h\}}P$ is nonzero at every target $g$ with $p(g)=h$ and $P[h,a]\ne0$.
Statement (iv) follows from the definitions.
\end{proof}

All the relations below are built from one guessed circuit by these literal operations.
No coefficients of a long list of rows are extracted, and no compiler to a common tensor layout is assumed.
A verifier that wants to use different layouts for different obligations has to check their link to this one source and pay for the check.

\subsubsection{One identity for a branching program}

Let $G$ be a branching program with start vertex $r$, set of accepting terminals $\mathrm{Acc}$, and set $V$ of nonterminal vertices, so that $r\in V$.
If $r$ is a terminal, unsatisfiability is decided at once, and we exclude this case.
For an input bit $i$ and a value $b$, let $p_{i,b}$ map every vertex of $V$ that tests the bit $i$ to its $b$-successor.
If there are unconditional vertices, let $p_*$ map each of them to its successor.
These maps have disjoint domains.
For a guessed circuit $Q$ put
\begin{equation}\label{eq:PL:Qint}
Q_{\mathrm{int}}=E_{V\setminus\{r\}}\,\pi(Q),\qquad \widehat{Q}=Q_{\mathrm{int}}+J_{\mathrm{Acc}} .
\end{equation}
In $\widehat{Q}$ the rows of the start vertex and of the rejecting terminals are zero by construction, and the rows of the accepting terminals are one; no guess can change these rows.
The residual of $G$ at $Q$ is the ordinary circuit
\begin{equation}\label{eq:PL:residual}
\mathcal{R}_G(Q)=Q_{\mathrm{int}}-L_{p_*}\bigl(\widehat{Q}\bigr)-\sum_{i=1}^{n}\ \sum_{b\in\{0,1\}}m_{i,b}\Bigl(L_{p_{i,b}}\bigl(\widehat{Q}\bigr)\Bigr),
\end{equation}
where the term with $p_*$ is omitted if there are no unconditional vertices.
It is syntactically set-multilinear, it has $T$ variables, and its size and the bit cost of its construction are at most
\begin{equation}\label{eq:PL:residual-size}
O_D\bigl(n(s+T+M+1)\polylog(s+T+M+n)\bigr).
\end{equation}
This counts every copied and masked circuit, all maps derived from the program, the complete description of the input and type extraction.

The polynomial $\mathcal{R}_G(Q)$ has degree $D$ or is zero.
This is the degree of the polynomial and not the complete formal degree of \cref{src:5.1} of the circuit: a guessed circuit may contain long computations with scalars, which do not change the polynomial but raise the complete formal degree.
The verifiers over finite fields used below need only the degree of the polynomial.

\begin{theorem}\label{app:PL:thm2}
For every guess $Q$, if $\mathcal{R}_G(Q)$ is the zero polynomial over $\F$, then $G$ is unsatisfiable.
Conversely, if $G$ is unsatisfiable and $Q_{\mathrm{int}}$ is the honest internal trace, that is, the table polynomial of $v_g(a)$ on the rows $g\in V\setminus\{r\}$ and of zero on all other rows, then $\mathcal{R}_G(Q)=0$.
Under the eventual bound with exponent $\kappa$ and with the partition of \cref{app:PL:prop1}, such an honest $Q$ exists with size $T^\kappa\log^{O(1)}T$.
\end{theorem}

The proof reads off one coefficient of the residual for each vertex and each input.
That coefficient is the guessed value of the vertex minus the guessed value of its successor on this input, so the residual vanishes exactly when every local step of the program is respected.
Starting from the terminals, whose rows are fixed, this forces every guessed value to be the true suffix value.

\begin{proof}
We compute the coefficient of $\mathcal{R}_G(Q)$ at the monomial of a pair $(v,a)$, using \cref{app:PL:lem1}(ii).
Let $v\in V\setminus\{r\}$ test the bit $i$, with successors $v_0$ and $v_1$.
The term $Q_{\mathrm{int}}$ contributes $Q_{\mathrm{int}}[v,a]=\widehat{Q}[v,a]$, since $J_{\mathrm{Acc}}$ vanishes on the row $v$.
The term $m_{i,b}(L_{p_{i,b}}(\widehat{Q}))$ contributes $\mathbf{1}[a_i=b]\,\widehat{Q}[v_b,a]$, so exactly one of the two masks survives.
No other term has $v$ in the domain of its map.
So the coefficient is
\[
\widehat{Q}[v,a]-\widehat{Q}[\sigma_a(v),a],
\]
where $\sigma_a(v)$ is the successor of $v$ on the input $a$.
For an unconditional vertex $v\in V\setminus\{r\}$ the same formula holds with its unique successor.
For $v=r$ the first term is zero by construction, and the coefficient is $-\widehat{Q}[\sigma_a(r),a]$.
At every other label, that is at terminals and at invalid labels, all terms vanish.
Different pairs $(v,a)$ give different monomials.
So $\mathcal{R}_G(Q)=0$ holds exactly when all these scalar equations hold, and there is no cancellation between different inputs or between different vertices.

Assume $\mathcal{R}_G(Q)=0$.
We show by induction in reverse topological order that $\widehat{Q}[v,a]=v_v(a)$ for every vertex $v$ and every input $a$.
At a terminal, $\widehat{Q}[v,a]$ is one for an accepting and zero for a rejecting terminal, which is its suffix value.
At $v\in V\setminus\{r\}$ the equation gives $\widehat{Q}[v,a]=\widehat{Q}[\sigma_a(v),a]$, which by induction equals $v_{\sigma_a(v)}(a)=v_v(a)$.
At $r$ the equation gives $\widehat{Q}[\sigma_a(r),a]=0$, and by induction the left side is $v_{\sigma_a(r)}(a)=v_r(a)$.
So $v_r(a)=0=\widehat{Q}[r,a]$, which also completes the induction at $r$.
Since $v_r(a)=0$ for every $a$, the program is unsatisfiable.
The argument applies to arbitrary field values of the guess and never assumes that they are $0$ or $1$.

Conversely, let $G$ be unsatisfiable and $Q_{\mathrm{int}}$ honest.
Then $\widehat{Q}[v,a]=v_v(a)$ for all $v\ne r$, and $\widehat{Q}[r,a]=0=v_r(a)$.
Suffix values satisfy $v_v(a)=v_{\sigma_a(v)}(a)$, so all equations hold, including the one at $r$.

For the size, apply \cref{app:PL:thm1} to the predicate that keeps only the rows in $V\setminus\{r\}$ and replaces all other rows by zero.
By \cref{app:PL:rem1}, $M+n=O_D(T)$, so \eqref{eq:PL:trace-size} is $T^\kappa\log^{O(1)}T$.
\end{proof}

The residual is an ordinary circuit, an input to an identity test in the ordinary sense.
This distinguishes it from a coefficientwise product that is only specified implicitly by its two factors.
What remains open for a particular verifier is whether it accepts the residual of some honest trace.

\subsubsection{Three obligations for a Boolean circuit}

For a Boolean circuit no conversion to a branching program is needed, but the relations at AND gates are not linear.
Let $\Phi$ be a circuit over AND and NOT whose output is an internal gate, with the packed variables of \cref{app:PL:packing}.
For an input row $g$ that reads the bit $i$, the canonical row is the table polynomial of $(g,a)\mapsto a_i$.
In the group that contains the bit $i$ it sums only the labels whose bit $i$ is one, and it sums all labels of the other groups.
Grouping the input rows that read the same bit, all canonical input rows have one circuit of size $O(nT+M)$.
Rows of constant gates with value one are given by \eqref{eq:PL:JA}, and rows with value zero are absent.

Let $Q_{\mathrm{int}}$ be the type extraction of a guessed trace, restricted by a row mask to the internal gates other than the output, and let $\widehat{Q}$ be $Q_{\mathrm{int}}$ plus the canonical input and constant rows.
So the output row of $\widehat{Q}$ is zero by construction.
Let $p_N$ map every NOT gate to its input, and let $p_0$ and $p_1$ map every AND gate to its first and to its second input.
Put
\begin{equation}\label{eq:PL:gate-tables}
A_N=E_{\mathrm{NOT}}\widehat{Q},\quad B_N=L_{p_N}\widehat{Q},\quad A=E_{\mathrm{AND}}\widehat{Q},\quad B=L_{p_0}\widehat{Q},\quad C=L_{p_1}\widehat{Q},
\end{equation}
where $E_{\mathrm{NOT}}$ and $E_{\mathrm{AND}}$ are the row masks of the NOT and of the AND gates.
The obligations are
\begin{align}
A_N+B_N-J_{\mathrm{NOT}}&=0,\label{eq:PL:not}\\
A\circ(J_{\mathrm{AND}}-C)=0,\qquad (B-A)\circ C&=0.\label{eq:PL:and}
\end{align}
There is one ordinary linear source and two sources that are coefficientwise annihilations of two factors.
All factors are ordinary table circuits of degree $D$, constructed at cost $O_D(n(s+T+M)\polylog(s+T+M+n))$.
The two factors of an annihilation may need different internal representations in a proof, but their ordinary sources are linked to the same $\widehat{Q}$.

\begin{theorem}\label{app:PL:thm3}
For every guess, if the identities \eqref{eq:PL:not} and \eqref{eq:PL:and} hold, then $\Phi$ is unsatisfiable.
If $\Phi$ is unsatisfiable, the honest packed trace satisfies all three identities.
Under the eventual bound with exponent $\kappa$, the honest packed trace has an ordinary circuit of size $T^\kappa\log^{O(1)}T$.
Consequently, sound accepting-zero verifiers for the three identities give a sound verifier of unsatisfiability for Boolean circuits, and this verifier accepts an unsatisfiable circuit whenever the three verifiers accept the identities of some honest trace.
\end{theorem}

\begin{proof}
At a fixed $(g,a)$ in an AND row write $A$, $B$, $C$ for the three guessed values.
The first annihilation says $A=AC$ and the second says $BC=AC$, so $A=BC$ for arbitrary field values, by \cref{src:19.3}.
Outside the AND rows all factors in \eqref{eq:PL:and} vanish, because $E_{\mathrm{AND}}$, $L_{p_0}$, $L_{p_1}$ and $J_{\mathrm{AND}}$ are supported on these rows.
By \cref{app:PL:lem1}(ii) a gate whose input feeds several gates gives each of them its own copy of the value, so no products across different gates and no multiplicities arise.
The linear relation gives $A_N=1-B_N$ at each NOT row.
By induction in topological order, starting from the canonical input rows, every guessed row of $\widehat{Q}$ other than the output equals the true value of its gate.
At the output row the relation of the output gate holds with the value zero, so the true output is zero on every input, and $\Phi$ is unsatisfiable.

For an honest trace the values $C$ are $0$ or $1$, so $A=BC$ implies both annihilations by \cref{src:19.3}, and the NOT relation holds exactly; at the output row the true value is zero because $\Phi$ is unsatisfiable.
The size bound is \cref{app:PL:thm1} with \cref{app:PL:rem1}.
\end{proof}

An ordinary identity test does not verify \eqref{eq:PL:and} at the cost of its factors.
Constructing their coefficientwise product is a separate task, as explained in \cref{sec:src:19.2}.
A verifier for ordinary identities, such as the one of the next subsection, can be applied to the residual \eqref{eq:PL:residual}, but it cannot be applied to \eqref{eq:PL:and} by reading the coefficientwise product as an ordinary product.

\subsection{A verifier based on coefficient extraction}\label{sec:app:PL:verifier}

The transfer of \cref{sec:app:PL:transfer} needs a sound verifier for the residual \eqref{eq:PL:residual}.
The endpoint in characteristic two uses the verifier of this subsection, and its caps are the ones quoted in \cref{src:19.3:rem1}.
The verifier works for any ordinary circuit and tests its coefficients at monomials of degree at most $d$.
It reads off each such coefficient as a function of a few label slots, by substituting into a truncated polynomial algebra.
The statement that some coefficient is nonzero then becomes the solvability of a system of polynomial equations over $\F$, whose unknowns are the slot labels and the scalar values of the gates.
The verifier searches for a refutation of this system in a finite-dimensional space of functions.
The size of that space is controlled by two caps: the number $k$ of slots on which a function may depend, which we call the slot support, and the total degree $E$ in the scalar unknowns, which we call the auxiliary degree.
Helper circuits may be supplied in addition; we call their total encoding length the aggregate helper encoding.
The verifier is sound for every input and every choice of helpers.
It is complete only for identities whose systems have refutations within the caps, and nothing in this paper shows that the residual of an honest trace has such refutations.

Fix a degree bound $d\ge1$.
Let $C$ be an ordinary circuit in variables $x_1,\dots,x_t$ with encoding length $s$.
We call an ordered tuple $e=(e_1,\dots,e_\ell)$ of positive integers with $e_1+\dots+e_\ell\le d$ a composition; there are $2^d-1$ of them.
For a composition $e$ let
\[
\mathcal{A}_e=\F[u_1,\dots,u_\ell]\big/\bigl(u_j^{\,e_j+1}:\ 1\le j\le\ell\bigr).
\]
It has the basis of monomials $u^m$ with $0\le m_j\le e_j$, of size $H_e=\prod_j(e_j+1)\le2^d$, and a product of two basis monomials is a basis monomial or zero.
For a tuple of slot labels $\lambda=(\lambda_1,\dots,\lambda_\ell)\in[t]^\ell$ let $\phi_\lambda:\F[x_1,\dots,x_t]\to\mathcal{A}_e$ be the ring homomorphism with
\[
\phi_\lambda(x_i)=\sum_{j:\ \lambda_j=i}u_j ,
\]
and let $c_e(\lambda)\in\F$ be the coefficient of $u^e$ in $\phi_\lambda(C)$.
Repeated labels are allowed.

\begin{lemma}\label{app:PL:lem2}
\begin{enumerate}[label=(\roman*)]
\item If $C$ computes the zero polynomial, then $c_e(\lambda)=0$ for all $e$ and $\lambda$.
\item If the labels $\lambda_1,\dots,\lambda_\ell$ are distinct, then $c_e(\lambda)$ is the coefficient of $C$ at the monomial $x_{\lambda_1}^{e_1}\cdots x_{\lambda_\ell}^{e_\ell}$.
\item All coefficients of $C$ at monomials of degree at most $d$ are zero if and only if $C(0)=0$ and $c_e(\lambda)=0$ for every composition $e$ and every $\lambda\in[t]^\ell$.
\end{enumerate}
\end{lemma}

\begin{proof}
Statement (i) holds because $\phi_\lambda$ is a homomorphism.
For (ii), $\phi_\lambda$ sends $x_{\lambda_j}$ to $u_j$ and every other variable to zero.
A monomial $x^\beta$ goes to zero unless its support lies in $\{\lambda_1,\dots,\lambda_\ell\}$, and then to $\prod_ju_j^{\beta_{\lambda_j}}$.
Its coefficient at $u^e$ is one if $\beta_{\lambda_j}=e_j$ for all $j$, that is, if $x^\beta$ is the monomial of (ii), and zero otherwise.
The truncation is a quotient by an ideal generated by monomials that does not contain $u^e$, so it does not change the coefficient of $u^e$.
No factorials and no interpolation occur, so this works in every characteristic; for example $x^p-x$ is detected by the composition $(p)$ although it vanishes at every point of $\F_p$.
For (iii), $\phi_\lambda$ maps a monomial of degree $m$ to a homogeneous polynomial of degree $m$ in the $u_j$, so $c_e(\lambda)$ is a linear combination of coefficients of $C$ at monomials of degree $e_1+\dots+e_\ell\le d$.
This proves one direction.
The other direction follows from (ii), since every monomial of degree between $1$ and $d$ can be written as in (ii) with distinct labels.
\end{proof}

Next we turn $c_e(\lambda)\ne0$ into a system of equations.
Fix a composition $e$.
Compile $C$ into a scalar evaluator over $\F$: every gate of $C$ becomes $H_e$ coordinates, its value in $\mathcal{A}_e$ in the monomial basis.
The variable $x_i$ has the coordinate $\mathbf{1}[\lambda_j=i]$ at $u_j$, for every slot $j$, and zero at all other basis monomials.
A constant has only the coordinate at $u^0$.
Addition and subtraction act on coordinates, and a product is the truncated convolution $(PR)_m=\sum_{\alpha+\beta=m}P_\alpha R_\beta$, with at most $H_e^2$ scalar products.
We give every coordinate of every gate, and every scalar product in a convolution, its own scalar unknown $z$.
The equations are $z-c$ for a constant $c$, $z-\mathbf{1}[\lambda_j=i]$ at an input coordinate, $z-(z'\pm z'')$ at a sum or difference, and $z-z'z''$ at a scalar product.
Let $z_y$ be the unknown of the coordinate of $u^e$ at the output.
We add one more unknown $z_{\mathrm{inv}}$ and the equation $z_yz_{\mathrm{inv}}-1$.
Helper circuits are ordinary circuits in $x_1,\dots,x_t$; they are compiled in the same way into further unknowns and equations of the same four kinds, each defining a new unknown by an operation on earlier unknowns, on constants or on slot indicators.
Let $N_z$ be the total number of scalar unknowns; then $N_z\le c_d(s+H+1)$ when the helpers for $e$ have encoding length $H$.

The equations are functions on $[t]^\ell\times\F^{N_z}$.
We work in the algebra $\mathcal{B}$ of all functions $[t]^\ell\times\F^{N_z}\to\F$.
For a slot $j$ and a label $a$ let $\delta_{j,a}$ be the function $\mathbf{1}[\lambda_j=a]$; the indicator of the last label is $\delta_{j,t}=1-\sum_{a<t}\delta_{j,a}$.
The canonical basis of $\mathcal{B}$ consists of the products
\begin{equation}\label{eq:PL:basis}
\Bigl(\prod_{j\in S}\delta_{j,a_j}\Bigr)\,z^\alpha,\qquad S\subseteq[\ell],\ a_j\in[t-1],\ \alpha\in\{0,\dots,q-1\}^{N_z}.
\end{equation}
These functions are linearly independent: the label parts are independent by evaluation at suitable points, in an order in which the evaluation matrix is triangular, and the monomials $z^\alpha$ are independent because a nonzero polynomial of degree less than $q$ in each variable does not vanish on all of $\F^{N_z}$.
Their number is $t^\ell q^{N_z}$, the dimension of $\mathcal{B}$.
So every function has a unique canonical representative.
Multiplying a basis element by $\delta_{j,a}$, or by an unknown $z_i$ followed by the reduction $z_i^q=z_i$, gives a single basis element or zero.

\begin{lemma}\label{app:PL:lem3}
The equations of the system for $e$, with any helper circuits, have a common zero in $[t]^\ell\times\F^{N_z}$ if and only if $c_e(\lambda)\ne0$ for some $\lambda$.
\end{lemma}

\begin{proof}
If $c_e(\lambda)\ne0$, give every unknown the value that the evaluator computes at $\lambda$, including the helper unknowns, and put $z_{\mathrm{inv}}=c_e(\lambda)^{-1}$.
Conversely, at a common zero the equations determine all unknowns from $\lambda$, by induction along the circuits, because every unknown is defined by one equation from earlier ones.
So $z_y=c_e(\lambda)$, and the last equation forces $z_y\ne0$.
\end{proof}

The helpers do not change the set of solutions, apart from adding the values of their unknowns, because they are defined by total operations.
No equation that asserts a relation, other than the definition of a gate, can be added in this way.

\begin{definition}\label{app:PL:def1}
Let $k\ge1$ and $E\ge2$.
The weighted space $W_{k,E}$ is the span of the basis elements \eqref{eq:PL:basis} with $\abs{S}\le k$ and $\alpha_1+\dots+\alpha_{N_z}\le E$.
The generators are the functions $\delta_{j,a}$ with $j\le\ell$, $a\le t-1$, and the unknowns $z_i$.
A derivation with caps $(k,E)$ is a finite sequence of elements of $W_{k,E}$ in which each element is an equation of the system, or a linear combination of earlier elements, or the product $gf$ of an earlier element $f$ and a generator $g$, reduced to canonical form, provided that $gf$ lies in $W_{k,E}$.
A refutation is a derivation that ends with the constant function $1$.
The closure of the system is the smallest subspace of $W_{k,E}$ that contains the equations and contains $gf$ whenever it contains $f$, $g$ is a generator and $gf\in W_{k,E}$.
\end{definition}

All equations lie in $W_{k,E}$, because each uses at most one slot and has degree at most two in the unknowns; if $k>\ell$, the cap on slots is $\ell$.
The dimension of $W_{k,E}$ is
\begin{equation}\label{eq:PL:dimW}
m_W=\Bigl[\sum_{j\le\min(k,\ell)}\binom{\ell}{j}(t-1)^j\Bigr]\cdot\#\Bigl\{\alpha\in\{0,\dots,q-1\}^{N_z}:\ \sum_i\alpha_i\le E\Bigr\}\le c_{d,E}\,(t+1)^k(N_z+1)^E .
\end{equation}

\begin{lemma}\label{app:PL:lem4}
\begin{enumerate}[label=(\roman*)]
\item The elements that occur in derivations with caps $(k,E)$ are exactly the elements of the closure.
\item The closure can be computed deterministically with $O\bigl((\ell t+N_z)(m_W+1)^4\bigr)$ operations in $\F$.
\item Every element of the closure vanishes at every common zero of the equations.
\end{enumerate}
\end{lemma}

\begin{proof}
For (i), the elements that occur in derivations form a subspace that contains the equations and is closed under the multiplication rule, so it contains the closure.
Conversely, by induction along a derivation, each of its elements lies in every subspace with these two properties.

For (ii), keep a basis of a subspace $J$, starting with the span of the equations.
For a generator $g$ the map $f\mapsto gf$ sends every basis element of $W_{k,E}$ to one basis element of $\mathcal{B}$ or to zero.
So the products of the current basis vectors with $g$ are supported on at most $m_W$ coordinates, and we can list those coordinates that lie outside $W_{k,E}$.
The kernel of the matrix of these outside coordinates consists exactly of the $f\in J$ with $gf\in W_{k,E}$.
We compute a basis of this kernel, multiply it by $g$ and adjoin the products to $J$ by Gaussian elimination, with $O(m_W^3)$ operations.
The kernel step matters: it allows to multiply a combination whose parts outside $W_{k,E}$ cancel, although none of its summands may be multiplied alone.
A sweep treats all $\ell(t-1)+N_z$ generators.
Every sweep but the last increases the dimension, so there are at most $m_W+1$ sweeps.
At the end $J$ contains the equations and is closed, and by induction every vector added lies in every closed subspace that contains the equations.
So $J$ is the closure.

For (iii), the equations vanish at a common zero, linear combinations of functions that vanish there vanish there, and a product $gf$ vanishes wherever $f$ does.
The canonical reduction is an equality of functions, so it does not affect this.
\end{proof}

Without the caps, every system without a common zero has a refutation: at each point some equation does not vanish; multiply it by the indicator of the point, which is a product of slot indicators and of univariate selectors in the unknowns, rescale, and add over all points.
This refutation has the size of the whole function algebra.
The caps make the search finite and small, and the verifier is complete exactly for identities whose systems are refuted within them.

\begin{theorem}\label{app:PL:thm4}
Let $d\ge1$, $k\ge1$ and $E\ge2$.
The verifier with slot support $k$ and auxiliary degree $E$ receives an ordinary circuit $C$ in $t$ variables of encoding length $s$, and for each composition $e$ a list of helper circuits, of aggregate encoding length $H$ over all compositions.
For every composition it computes the closure of the system with its helpers, and it accepts $e$ if $1$ lies in the closure.
It accepts $C$ if it accepts every composition and $C(0)=0$.
\begin{enumerate}[label=(\roman*)]
\item If the verifier accepts, then every coefficient of $C$ at a monomial of degree at most $d$ is zero, whatever the helpers. In particular it accepts no nonzero polynomial of degree at most $d$.
\item It accepts if and only if $C(0)=0$ and for every composition the system with its helpers has a refutation with caps $(k,E)$.
\item It runs in time
\begin{equation}\label{eq:PL:if-cost}
O_{\F,d,E}\bigl((s+H+2)^{4E+8}(t+2)^{4k+8}\bigr),
\end{equation}
including the construction of the evaluators for all compositions.
\end{enumerate}
\end{theorem}

\begin{proof}
For (i), suppose that some coefficient of $C$ at a monomial of degree between $1$ and $d$ is not zero.
By \cref{app:PL:lem2} there are a composition $e$ and a tuple $\lambda$ with $c_e(\lambda)\ne0$.
By \cref{app:PL:lem3} the system for $e$, with whatever helpers were supplied, has a common zero.
By \cref{app:PL:lem4}(iii) every element of the closure vanishes there, so $1$ is not in the closure and $e$ is rejected.
If the constant coefficient is not zero, the test $C(0)=0$ rejects.
Statement (ii) is \cref{app:PL:lem4}(i).

For (iii), there are $2^d-1$ compositions, each with at most $d$ slots and $H_e\le2^d$, so these numbers are constants for fixed $d$.
For a composition whose helpers have encoding length $H_e'\le H$ we have $N_z\le c_d(s+H_e'+1)$, and by \eqref{eq:PL:dimW} $m_W\le c_{d,E}(t+1)^k(s+H+2)^E$.
By \cref{app:PL:lem4}(ii) the closure costs
\[
O\bigl((dt+N_z)(m_W+1)^4\bigr)=O_{d,E}\bigl((t+1)^{4k+1}(s+H+2)^{4E+1}\bigr)
\]
operations in $\F$, each of constant bit cost.
Indexing the slot tuples and exponent vectors costs $O_{d,E}(\log(t+N_z+2))$ bits per access, and reading the circuits and building the evaluators costs a polynomial in $s+H$ for fixed $d$.
Raising the exponents from $4E+1$ and $4k+1$ to $4E+8$ and $4k+8$ absorbs these logarithmic and polynomial factors.
\end{proof}

\begin{corollary}\label{app:PL:cor1}
If the aggregate helper encoding satisfies $H\le s^c$ for a constant $c$, the verifier of \cref{app:PL:thm4} costs $O_{\F,d,E,c}\bigl((s+2)^{a}(t+2)^{b}\bigr)$ with
\begin{equation}\label{eq:PL:ab}
a=\max(1,c)\,(4E+8),\qquad b=4k+8 .
\end{equation}
\end{corollary}

\begin{proof}
Put $c_*=\max(1,c)$.
Then $s+H+2\le2(s+2)^{c_*}$, and \eqref{eq:PL:if-cost} gives the bound.
\end{proof}

The verifier works on ordinary circuits and needs no common tensor layout.
All its constraints come from the given circuit and from helper circuits that are checked to be total definitions.
Helpers chosen separately for different compositions are allowed, and their total encoding is what $H$ counts.

\subsection{The transfer with an absorbed selector}\label{sec:app:PL:transfer}

We now combine the packing with verifiers.
Under the eventual bound, a nondeterministic algorithm guesses a packed trace and proof data and runs sound verifiers on the residual of a branching program or on the three obligations of a circuit.
Its running time is a power of the alphabet $T$, and the exponent is determined by how the costs of the verifiers grow with the resources they read.
The definition below fixes the quantities that enter this exponent and the completeness property that the transfer assumes.
That property is the one hypothesis of this subsection that is not proved; in \cref{sec:app:PL:resources} we drop it and obtain the theorem with three branches.
The bound on the running time, the conversion from branching programs to circuits through formulas, and the transfer itself follow.

\begin{definition}\label{app:PL:def2}
Fix $D$ and $\F$.
An interface is a sound accepting-zero verifier for one kind of obligation.
For branching programs there is one interface, for the residual \eqref{eq:PL:residual}.
For Boolean circuits there are interfaces for the syntax and the input rows, for the linear identity \eqref{eq:PL:not}, and for the two annihilations \eqref{eq:PL:and}.
Each interface must be sound for every guess, not only on a declared class of honest inputs.
The resource of an interface is everything it reads: proof strings, auxiliary circuits, checks of membership and of links to the source, all bit encodings, and the encoding of the ordinary source itself.
For a parameter $s$, the size of the ordinary source, we assume that the total resource satisfies
\begin{equation}\label{eq:PL:resource}
R\le C_D\,s^{\sigma}T^{\tau}\log^{O_D(1)}(s+T),\qquad \sigma>0,\ \tau\ge0,
\end{equation}
and that interface $i$ costs $R^{a_i}T^{b_i}\poly_D(\log(s+T))$, with $a_i\ge1$ and $b_i\ge0$.
An overhead that is not covered by this bound gets its own pair of exponents and is included in the maximum below; the canonical data of cost $O(nT)$ contribute exponent one.
For an interface that reads only the ordinary source one takes $\sigma=1$ and $\tau=0$.
The exponent of the transfer is
\begin{equation}\label{eq:PL:theta}
\theta_D(\kappa)=\max\Bigl\{1,\ \max_i\bigl[a_i(\sigma\kappa+\tau)+b_i\bigr]\Bigr\}.
\end{equation}
The hypothesis of honest completeness for $\kappa$ and a size cap says: whenever the eventual bound holds with exponent $\kappa$, every sufficiently large unsatisfiable input within the size cap has one honest packed trace of size $s=T^\kappa\polylog T$, together with proof data on which the interfaces accept the sources, \eqref{eq:PL:residual} or \eqref{eq:PL:not}--\eqref{eq:PL:and}, within \eqref{eq:PL:resource} and all time caps.
\end{definition}

The part of this property that concerns the size of the honest trace is \cref{app:PL:thm1}, and it is proved.
The part that concerns accepting proof data is a hypothesis.
It asks for one honest trace with accepted proofs for each input.
It does not ask that every representation of an honest table have an economical proof.
Different obligations may use different charts or layouts, provided each of them is linked soundly to its literal source derived from the same trace.
Separately chosen small representations without checked links do not satisfy the property.
If all overhead is part of the first interface and its exponent is at least one, \eqref{eq:PL:theta} is just the maximum over the interfaces of the mixed exponent $a_i(\sigma\kappa+\tau)+b_i$.

\begin{proposition}\label{app:PL:prop2}
Assume the eventual bound with exponent $\kappa$, sound interfaces as in \cref{app:PL:def2}, and the hypothesis of honest completeness, and put $\theta=\theta_D(\kappa)$.
On inputs with $n$ input bits and $M\le2^{\rho n}$ rows, use the partition of \cref{app:PL:prop1}, guess a trace and all proof data within the caps, and run the verifiers.
This nondeterministic algorithm accepts only unsatisfiable inputs, it accepts every sufficiently large unsatisfiable input, and it runs in time
\begin{equation}\label{eq:PL:time}
2^{[\theta\max\{\rho,(1+\rho)/D\}+o(1)]\,n}.
\end{equation}
If
\begin{equation}\label{eq:PL:rho-cap}
0<\rho<\min\Bigl\{\frac12,\ \frac1{\theta+1},\ \frac{D-\theta}{D+\theta}\Bigr\},
\end{equation}
the running time is $O(2^{(1-\rho)n})$.
\end{proposition}

\begin{proof}
Every accepting computation has passed sound verifiers on the sources, so the input is unsatisfiable by \cref{app:PL:thm2} or \cref{app:PL:thm3}.
Every sufficiently large unsatisfiable input has an accepting computation by the hypothesis of honest completeness.

For the time, the guessed trace has size at most $T^\kappa\polylog T$, so the resource is at most $T^{\sigma\kappa+\tau+o(1)}$ by \eqref{eq:PL:resource}, and interface $i$ costs $T^{a_i(\sigma\kappa+\tau)+b_i+o(1)}\le T^{\theta+o(1)}$.
The guesses have at most the length of the resource.
The construction of the residual or of the obligations, with its graph maps, masks, copies and canonical rows, costs $T^{1+o(1)}$ by \eqref{eq:PL:residual-size}, and $1\le\theta$.
There is no factor $M$ for checking the gates one by one, because all copies are already counted in \eqref{eq:PL:residual-size}.
Factors polynomial in $n$ are $2^{o(n)}$.
By \eqref{eq:PL:logT}, $T^{\theta}\le2^{\theta n\max\{\rho,(1+\rho)/D\}+O_D(1)}$, which proves \eqref{eq:PL:time}.

A maximum is less than $1-\rho$ if and only if both of its terms are.
So the exponent in \eqref{eq:PL:time} without the term $o(1)$ is less than $1-\rho$ if and only if
\[
(\theta+1)\rho<1,\qquad \frac{\theta(1+\rho)}{D}+\rho<1 .
\]
The second inequality is $\rho(D+\theta)<D-\theta$.
So these are the last two conditions of \eqref{eq:PL:rho-cap}, and since they are strict they absorb the term $o(1)$ for large $n$.
Fixed rational approximations from inside to the exponents and caps suffice for the algorithm.
The finitely many lengths below the thresholds can be hardwired, as in \cite{CGGM26}; there is no assumption that the threshold of the eventual bound is computable from a description of the input.
\end{proof}

For a circuit the algorithm of \cref{app:PL:prop2} decides unsatisfiability of circuits, which is what \cref{src:19.4}(ii) requires.
For a branching program it decides only the unsatisfiability of branching programs, and no conversion of arbitrary circuits into branching programs of polynomial size is known or assumed.
The next proposition bridges this difference under the same bound on $U_N$, through small formulas.

\begin{proposition}\label{app:PL:formulas}
Fix $\F$, $\kappa\ge1$ and $0<\lambda\le1/2$, and assume the eventual bound $\operatorname{asize}_{\F}(U_N)\le N^\kappa$.
Suppose that a nondeterministic algorithm decides, for all sufficiently large $n$, the unsatisfiability of branching programs with $n$ inputs and at most $2^{\lambda n}$ vertices in time $O(2^{(1-\lambda)n})$, that is, it has an accepting computation exactly on the unsatisfiable programs.
Let $\zeta=\lambda/4$ and $\eta=\eta(\F,\kappa,\zeta)$ be as in \cref{app:PL:imp2}.
Then for every $\rho$ with
\begin{equation}\label{eq:PL:rho-bp}
0<\rho<\min\{\eta,\ \lambda/2\}
\end{equation}
there is a nondeterministic algorithm that decides the unsatisfiability of Boolean circuits with $n$ inputs and size at most $2^{\rho n}$ in time $O(2^{(1-\rho)n})$.
\end{proposition}

The idea is to guess, for every gate, a formula for the function of the gate, and to check each local step with the algorithm for branching programs.
Formulas exist by \cref{app:PL:imp2}, and formulas convert into branching programs of the same size.
This is the argument of \cite[Lemma 6.7]{CGGM26}, written out with its costs.

\begin{proof}
Let $D'$ be a circuit over AND, OR and NOT with $n$ inputs and $M\le2^{\rho n}$ gates.
The algorithm guesses for every gate $g$ a formula $F_g$ of size at most $2^{\zeta n}$ in the $n$ inputs.
For every gate it forms a check formula: $F_g\oplus x_i$ at an input gate that reads $x_i$, $F_g\oplus\neg F_h$ at a gate $g=\neg h$, and $F_g\oplus(F_h\wedge F_{h'})$ or $F_g\oplus(F_h\vee F_{h'})$ at a gate with two inputs.
For the output gate it also takes the formula $F_{\mathrm{out}}$ itself.
Writing $\oplus$ with AND, OR and NOT at most doubles the size, so every check formula has size $O(2^{\zeta n})$.
By \cref{app:PL:imp3} every check formula converts into a branching program with $O(2^{\zeta n})$ vertices, which is at most $2^{\lambda n}$ for large $n$ because $\zeta<\lambda$.
The algorithm runs the given algorithm on all these programs and accepts if all of them are found unsatisfiable.

If all check programs are unsatisfiable, every check formula is identically zero.
By induction along the circuit, $F_g$ then computes the function of the gate $g$, for every gate; and $F_{\mathrm{out}}$ is identically zero, so $D'$ is unsatisfiable.
A malicious choice of formulas cannot change this, since each local step is checked on all inputs.
Conversely, let $D'$ be unsatisfiable.
The function of every gate is computed by a subcircuit of size at most $2^{\rho n}\le2^{\eta n}$, so by \cref{app:PL:imp2} it has a formula of size at most $2^{\zeta n}$ for large $n$.
With these formulas every check formula is identically zero, and the algorithm has an accepting computation.

There are $O(2^{\rho n})$ checks, each in time $O(2^{(1-\lambda)n})$, so they take $O(2^{(1-\lambda+\rho)n})$.
Writing and converting the formulas takes $2^{(\rho+\zeta)n}\poly(n)$.
Since $2\rho<\lambda\le1/2$, we have $1-\lambda+\rho<1-\rho$ and $\rho+\zeta<3\lambda/4\le3/8<1-\rho$, so the total time is $O(2^{(1-\rho)n})$.
Finitely many small lengths are hardwired.
\end{proof}

The exponent $\rho$ of the circuits is smaller than the exponent $\lambda$ of the branching programs, and the two must not be confused.

\begin{theorem}\label{app:PL:thm5}
Assume sound interfaces and the hypothesis of honest completeness for $\kappa$, and assume
\begin{equation}\label{eq:PL:theta-cond}
a_i(\sigma\kappa+\tau)+b_i<D\quad\text{for every }i,\qquad \theta_D(\kappa)<D .
\end{equation}
Then either the Boolean alternative $\NE\not\subseteq\SIZE[2^n/(2n)]$ holds, or the same family $U_N$ requires ordinary circuits of size greater than $N^\kappa$ for infinitely many $N$.
For interfaces on the obligations of circuits, the nondeterministic algorithm for unsatisfiability works at every fixed $\rho$ in \eqref{eq:PL:rho-cap}, in time $O(2^{(1-\rho)n})$.
For the interface on the residual of branching programs, \eqref{eq:PL:rho-cap} bounds the exponent $\lambda$ of the size of the programs, and the exponent of the circuits is then given by \eqref{eq:PL:rho-bp}.
\end{theorem}

\begin{proof}
Assume the eventual bound with exponent $\kappa$; we show the Boolean alternative.
By \eqref{eq:PL:theta-cond}, $(D-\theta)/(D+\theta)>0$, so the range \eqref{eq:PL:rho-cap} is not empty.

For circuits, \cref{app:PL:prop2} gives, for a fixed $\rho$ in \eqref{eq:PL:rho-cap}, a nondeterministic algorithm for the unsatisfiability of circuits of size at most $2^{\rho n}$ in time $O(2^{(1-\rho)n})$, with $0<\rho<1/2$.
\Cref{src:19.4}(ii), under the same eventual bound, gives the Boolean alternative.

For branching programs, \cref{app:PL:prop2} with $\lambda$ in place of $\rho$, for a fixed $\lambda$ in \eqref{eq:PL:rho-cap}, gives the algorithm that \cref{app:PL:formulas} needs, and $\lambda<1/2$.
\Cref{app:PL:formulas} gives an algorithm for circuits at every $\rho$ in \eqref{eq:PL:rho-bp}, and \cref{src:19.4}(ii) again gives the Boolean alternative.

So the eventual bound implies the Boolean alternative.
If the Boolean alternative fails, the eventual bound fails, which means that $\operatorname{asize}_{\F}(U_N)>N^\kappa$ for infinitely many $N$.
\end{proof}

The common family $U_N$ is essential for the last step: the bound and the lower bound refer to the same family at the same exponent.
Absorbing the selector into the first group keeps the arithmetic endpoint of \cref{src:19.5}, as computed in \cref{app:PL:mixed}, and it does not decide which branch holds.

\subsection{Accounts of the mixed exponents}\label{app:PL:mixed}

The transfer of \cref{app:PL:thm5} gives an arithmetic branch only for exponents $\kappa$ in a certain window, and the window depends on how the costs of the verifiers mix the size of the source with the number of native variables.
This subsection computes these accounts.
It derives the window of the packed transfer and the consequence of unbounded windows.
It compares packing with checking every node separately, because neither method is better in all cases, and it gives the account for checks of single gates that \cref{sec:app:PL:coherent-data} uses.
At the end it specializes to the verifier of \cref{sec:app:PL:verifier} and computes the endpoint in characteristic two that \cref{src:19.3:rem1} quotes.

\begin{proposition}\label{app:PL:prop3}
\begin{enumerate}[label=(\roman*)]
\item Without separately charged overheads, the condition \eqref{eq:PL:theta-cond} holds for an exponent $\kappa>1$ if and only if
\begin{equation}\label{eq:PL:interval}
1<\kappa<\min_i\frac{D-b_i-a_i\tau}{a_i\sigma}.
\end{equation}
\item Suppose that along an infinite sequence of fixed degrees $D$ the right endpoints in \eqref{eq:PL:interval} are unbounded, that the same family $U_N$ is used throughout, and that the hypothesis of honest completeness holds at each of these degrees. Then either the Boolean alternative holds or $\VP_{\F}\ne\VNP_{\F}$.
\end{enumerate}
\end{proposition}

\begin{proof}
For (i), since $a_i\sigma>0$, the inequality $a_i(\sigma\kappa+\tau)+b_i<D$ is equivalent to $\kappa<(D-b_i-a_i\tau)/(a_i\sigma)$, and the term $1$ in \eqref{eq:PL:theta} is less than $D\ge2$.

For (ii), suppose that the Boolean alternative fails, and let $c\ge1$.
Choose a degree $D$ of the sequence whose endpoint exceeds $c+1$, and apply \cref{app:PL:thm5} at that degree with an exponent $\kappa\in(c,c+1)$ inside the window.
It gives $\operatorname{asize}_{\F}(U_N)>N^{\kappa}\ge N^{c}$ for infinitely many $N$.
Since $c$ was arbitrary, $U_N$ has no ordinary circuits of polynomial size, so it is not in $\VP_{\F}$; it is in $\VNP_{\F}$ by \cref{src:19.4}.
\end{proof}

A numerical endpoint alone is not enough for (ii): the hypothesis of honest completeness must hold at each of the degrees, for the same family.

Packing removes the factor $M$ of separate checks, but it lets the selector labels enter the alphabet $T$.
The next proposition makes the comparison exact.
For a check of single nodes we write
\[
A_i=a_i\sigma\kappa,\qquad B_i=a_i\tau+b_i,
\]
and we include in this list any separately charged handling term; the pair $(A_0,B_0)=(0,1)$ covers the canonical work on the alphabet of one node.
Interfaces that read the ordinary source, with $a_i\ge1$ and $\kappa\ge1$, already dominate this pair.

\begin{proposition}\label{app:PL:prop4}
Let $\theta=\theta_D(\kappa)<D$ be the exponent of \eqref{eq:PL:theta}, and let $t=\Theta_D(2^{n/D})$ be the balanced alphabet of one node.
\begin{enumerate}[label=(\roman*)]
\item Checking every node separately, with $M\le t$, has total exponent $\rho+\theta/D$, and it works for every
\begin{equation}\label{eq:PL:pernode}
\rho<\min\Bigl\{\frac12,\ \frac1D,\ \frac{D-\theta}{2D}\Bigr\}.
\end{equation}
\item The packed method in the balanced regime works for every
\begin{equation}\label{eq:PL:packed-bal}
\rho<\min\Bigl\{\frac12,\ \frac1{D-1},\ \frac{D-\theta}{D+\theta}\Bigr\}.
\end{equation}
Every cap in \eqref{eq:PL:packed-bal} is at least the corresponding cap in \eqref{eq:PL:pernode}. When the condition on the saving binds, the ratio of the caps is $2D/(D+\theta)>1$; it tends to two as $\theta/D$ tends to zero, and to one near the threshold $\theta=D$.
\item Checking every node separately without the restriction $M\le t$, each honest row has size $(t+M)^\kappa\polylog(t+M)$, and the exact sufficient cap from this accounting is
\begin{equation}\label{eq:PL:pernode-free}
\rho<\min\Bigl\{\frac12,\ \min_i\frac{D-A_i-B_i}{2D},\ \min_i\frac{D-B_i}{D(A_i+2)}\Bigr\}.
\end{equation}
\item With $d$ balanced groups of input bits and one additional group that contains only the selector, the degree is $D=d+1$, the alphabet is $T=\Theta_d(2^{n/d}+M)$, the source has size $T^\kappa\polylog T$, the running time is $2^{\theta\max(\rho,1/d)n+o(n)}$, the method requires $\theta<d=D-1$, and it works for every
\begin{equation}\label{eq:PL:separate}
\rho<\min\Bigl\{\frac12,\ \frac1{\theta+1},\ 1-\frac{\theta}{D-1}\Bigr\}.
\end{equation}
\end{enumerate}
\end{proposition}

\begin{proof}
For (i), the honest table of one node has size $t^\kappa\polylog t$ when $M\le t$, so one node costs $t^{\theta+o(1)}=2^{(\theta/D)n+o(n)}$, and there are $M\le2^{\rho n}$ nodes.
The total exponent $\rho+\theta/D$ is less than $1-\rho$ if and only if $\rho<(D-\theta)/(2D)$, and $M\le t$ holds for $\rho<1/D$ and large $n$.

For (ii), if $\rho<1/(D-1)$, then $\rho\le(1+\rho)/D$, so the maximum in \eqref{eq:PL:time} is $(1+\rho)/D$.
The condition $\theta(1+\rho)/D<1-\rho$ is $\rho<(D-\theta)/(D+\theta)$, as in the proof of \cref{app:PL:prop2}.
The comparison of the caps uses $1/(D-1)\ge1/D$ and $D+\theta\le2D$.

For (iii), a node of size $(t+M)^\kappa\polylog(t+M)$ has $\log_2$ of its size at most $\kappa n\max(\rho,1/D)+o(n)$, so by \eqref{eq:PL:resource} interface $i$ costs $2^{[A_i\max(\rho,1/D)+B_i/D]n+o(n)}$.
With $M$ nodes the condition is
\[
2\rho+A_i\max(\rho,1/D)+B_i/D<1\qquad\text{for every }i.
\]
If $\rho\le1/D$ it reads $\rho<(D-A_i-B_i)/(2D)$, and it then implies $\rho<(D-B_i)/(D(A_i+2))$, because $A_i\rho\le A_i/D$.
If $\rho\ge1/D$ it reads $\rho<(D-B_i)/(D(A_i+2))$, and it then implies the first inequality, because $A_i/D\le A_i\rho$.
So the condition is equivalent to the conjunction of the last two caps in \eqref{eq:PL:pernode-free}.

For (iv), the source has size $T^\kappa\polylog T$ by \cref{app:PL:thm1}, and $\log_2T\le n\max(\rho,1/d)+O_d(1)$ because the selector group has $\Theta(M)$ labels and the other groups $\Theta_d(2^{n/d})$ labels.
So the time is $2^{\theta\max(\rho,1/d)n+o(n)}$.
If $\rho\ge1/d$ the condition $\theta\rho<1-\rho$ is $\rho<1/(\theta+1)$; if $\rho<1/d$ the condition $\theta/d<1-\rho$ is $\rho<1-\theta/(D-1)$.
\end{proof}

The separate selector group is convenient when existing blocks must stay fixed, but it costs one degree in the endpoint; \cref{app:PL:prop1} avoids this loss by changing the partition.
Neither construction introduces multiplicities of coefficients.
The better of \eqref{eq:PL:rho-cap} and \eqref{eq:PL:pernode-free} applies, each with its own honest-completeness condition, since proofs of packed tables and proofs of single tables are not the same class.
For a large exponent $b_i$ of the alphabet, \eqref{eq:PL:pernode-free} can exceed \eqref{eq:PL:rho-cap}, because packing exposes the selector alphabet to that exponent.
When the condition on the saving binds at small $\rho$, \eqref{eq:PL:packed-bal} improves strictly on \eqref{eq:PL:pernode} and on the first cap of \eqref{eq:PL:pernode-free}.

\begin{example}\label{app:PL:ex1}
Let $D=20$ and let there be one interface.
For $(A,B)=(5,10)$, the separate checks of \eqref{eq:PL:pernode-free} allow $\rho<\min\{1/8,1/14\}=1/14$, while packing with $\theta=A+B=15$ allows $\rho<\min\{1/16,1/7\}=1/16$ by \eqref{eq:PL:rho-cap}; here the separate checks are better.
For $(A,B)=(18,1)$, the separate checks allow $\rho<\min\{1/40,19/400\}=1/40$, while packing with $\theta=19$ allows $\rho<\min\{1/20,1/39\}=1/39$; here packing is better.
Both pairs satisfy the same condition $A+B<D$ on the endpoint.
\end{example}

The last subsection of this appendix treats checks of single gates with coherent honest data, where the verifier reads one shared representation of all gates.
Its account is the following.

\begin{proposition}\label{app:PL:prop5}
Use the tables of \cref{src:19.5}, on $d$ balanced blocks with $t=\Theta_d(2^{n/d})$, and assume the eventual bound with exponent $\kappa$.
Suppose that every sufficiently large unsatisfiable Boolean circuit of size $M\le2^{\rho n}$ has one coherent system of honest gate representations, with accepting proofs of all the relations that the verification of \cref{src:19.5} checks, by sound verifiers whose total charged cost, including all representations, proof bits, links and syntax, is $\poly_d(n)\,M^{\alpha_d}\,t^{\theta_d+o(1)}$ with $\theta_d<d$.
If $\rho$ is rational with
\begin{equation}\label{eq:PL:aggregate}
0<\rho<\min\{1/d,\ 1/2\},\qquad (\alpha_d+1)\rho+\theta_d/d<1,
\end{equation}
then unsatisfiability of circuits of size at most $2^{\rho n}$ is decided nondeterministically in time $O(2^{(1-\rho)n})$, and the Boolean alternative holds.
Hence, under these completeness assumptions, either the Boolean alternative holds or $\operatorname{asize}_{\F}(U_N)>N^\kappa$ for infinitely many $N$.
\end{proposition}

\begin{proof}
The algorithm guesses the shared representation and all proofs and runs the verifiers.
It is sound by \cref{src:19.3} and topological induction, as in the proof of \cref{src:19.5}.
It is complete on large unsatisfiable inputs by assumption.
Its time is $\poly(n)\,2^{\alpha_d\rho n}\,2^{(\theta_d/d)n+o(n)}$, and this is $O(2^{(1-\rho)n})$ for large $n$ by the second condition in \eqref{eq:PL:aggregate}.
The condition $\rho<1/d$ gives $M\le t$, which is what the size bound of the honest data uses.
\Cref{src:19.4}(ii) gives the Boolean alternative, and contraposition gives the last statement.
\end{proof}

The factor $M^{\alpha_d}$ cannot be dropped: an aggregate check of single gates pays a polynomial in the number of gates, and the cap on $\rho$ must absorb it.

We now specialize to the verifier of \cref{sec:app:PL:verifier}, applied to the residual of a branching program.
It reads the residual, of encoding length $s$, and helper circuits of aggregate encoding $H\le s^c$, and by \cref{app:PL:cor1} it costs $(s+2)^a(T+2)^b$ up to a constant.
The encoding of the residual is $T^{\kappa+o(1)}$ for an honest trace of size $T^\kappa\polylog T$, by \eqref{eq:PL:residual-size}.
So the interface has $\sigma=1$, $\tau=0$ and the exponents \eqref{eq:PL:ab}.

\begin{proposition}\label{app:PL:prop6}
For the verifier of \cref{app:PL:thm4} on the residual, with slot support $k$, auxiliary degree $E$ and aggregate helper encoding $H\le s^c$, the exponent is $\theta=\max\{1,a\kappa+b\}$ with $a=\max(1,c)(4E+8)$ and $b=4k+8$, and the window \eqref{eq:PL:interval} is
\begin{equation}\label{eq:PL:if-window}
1<\kappa<\frac{D-4k-8}{\max(1,c)\,(4E+8)} .
\end{equation}
If $k\le\delta D$ for a fixed $\delta<1/4$, $E=o(D)$ and $c$ is fixed, the right endpoint is unbounded as $D$ grows.
\end{proposition}

\begin{proof}
The formula is \eqref{eq:PL:interval} with one interface, $\sigma=1$ and $\tau=0$.
With $k\le\delta D$ the numerator is at least $(1-4\delta)D-8$, which grows linearly in $D$, while the denominator is $o(D)$.
\end{proof}

The endpoint in \cref{app:PL:prop6} is a numerical statement.
It becomes a statement about lower bounds only through \cref{app:PL:thm5}, and therefore only together with the hypothesis of honest completeness for this verifier, which is not proved.

The endpoint quoted in \cref{src:19.3:rem1} is the following choice.
Over $\F_2$ take native degree $D=72$, exponent $\kappa=2$, slot support $k=1$, auxiliary degree $E=4$, and an aggregate helper cap $H\le s$, where $s$ is the full binary encoding length of the residual and the helper circuits of all compositions are counted together.
The verifier admits every $k\ge1$ and $E\ge2$, so these caps are allowed.
All compositions of total degree at most $72$ must be refuted, after their helper circuits are supplied, and the constant coefficient must be zero; the number of compositions is the constant $2^{72}-1$.
Measuring $s$ and $H$ as full encodings makes the reading, the validation and the references to gates part of the cost.
The construction of the residual, with type extraction, maps derived from the program and masks, is part of $s$ by \eqref{eq:PL:residual-size}.

\begin{proposition}\label{app:PL:prop7}
For this choice:
\begin{enumerate}[label=(\roman*)]
\item The exponents of \eqref{eq:PL:ab} are $a=4E+8=24$ and $b=4k+8=12$, and the exponent of the checker is $\theta=a\kappa+b=60<72$.
\item The exponent $\lambda=1/64$ for the size of the branching programs satisfies \eqref{eq:PL:rho-cap}, since
\[
\frac1{64}<\min\Bigl\{\frac12,\ \frac1{61},\ \frac{12}{132}\Bigr\}=\frac1{61}.
\]
\item On branching programs with at most $2^{n/64}$ vertices,
\[
\max\Bigl\{\lambda,\ \frac{1+\lambda}{72}\Bigr\}=\max\Bigl\{\frac1{64},\ \frac{65}{4608}\Bigr\}=\frac1{64},
\]
so the verifier runs in time $2^{(15/16+o(1))n}$, since $60/64=15/16$. This is below the required $O(2^{63n/64})$, with exponent slack $63/64-15/16=3/64$.
\item The right endpoint of \eqref{eq:PL:if-window} is $(72-12)/24=5/2$, so $\kappa=2$ lies strictly inside the window.
\item The exponent of the circuits obtained by \cref{app:PL:formulas} is any $\rho<\min\{\eta(\F_2,2,1/256),\ 1/128\}$.
\end{enumerate}
\end{proposition}

\begin{proof}
With $c=1$ we have $\max(1,c)=1$, so $a=4\cdot4+8=24$ and $b=4\cdot1+8=12$, and $\theta=\max\{1,24\cdot2+12\}=60$.
Further $1/(\theta+1)=1/61$ and $(D-\theta)/(D+\theta)=12/132=1/11$, and $1/64<1/61$.
Next, $(1+1/64)/72=65/(64\cdot72)=65/4608<72/4608=1/64$.
By \cref{app:PL:prop2} the time is $2^{[60\cdot(1/64)+o(1)]n}=2^{(15/16+o(1))n}$, and $15/16=60/64<63/64$.
For (iv), $(D-b)/a=60/24=5/2>2$.
For (v), \cref{app:PL:formulas} with $\lambda=1/64$ uses $\zeta=\lambda/4=1/256$ and $\lambda/2=1/128$.
\end{proof}

\subsection{The theorem on proof resources of packed branching programs}\label{sec:app:PL:resources}

The transfer of \cref{app:PL:thm5} assumes that honest traces have accepted proofs.
If we drop this assumption, the same argument still proves a statement, but with three branches: one of the two lower bounds holds, or honest proofs within the budget fail to exist for infinitely many input lengths.
The third branch is a lower bound for a specified proof resource and not for ordinary circuits.
The statement is proved for any sound verifier of residuals, and then specialized to the parameters that \cref{src:21.10:rem1} states.

Fix $\F$, $D$, the partition of \cref{app:PL:prop1}, an exponent $\kappa>1$ and a constant $c_0\ge0$.
For a branching program $G$ with $n$ inputs, the source cap is the bound $T^\kappa\log^{c_0}T$ on the size of a guessed circuit $Q$.
We take $c_0$ at least the exponent of the logarithm in \cref{app:PL:thm2} for $\F$ and $\kappa$, so that under the eventual bound every large unsatisfiable program has an honest trace within the source cap; the proofs below do not use this choice.
Let $V$ be an interface for the residual in the sense of \cref{app:PL:def2}, with resource bound \eqref{eq:PL:resource} for the source size $s=T^\kappa\log^{c_0}T$.
We say that an unsatisfiable program $G$ has an honest proof within the budget if there are a circuit $Q$ within the source cap and proof data within the resource bound on which $V$ accepts $\mathcal{R}_G(Q)$.
Any such $Q$ is honest: $V$ is sound, so $\mathcal{R}_G(Q)=0$, and the proof of \cref{app:PL:thm2} shows that every row of $Q_{\mathrm{int}}$ is then the true suffix value.

\begin{theorem}\label{app:PL:thm6}
Let $V$, $\kappa$ and $c_0$ be as above, let $\theta=\theta_D(\kappa)<D$, and let $\lambda$ satisfy
\[
0<\lambda<\min\Bigl\{\frac12,\ \frac1{\theta+1},\ \frac{D-\theta}{D+\theta}\Bigr\}.
\]
Do not assume honest completeness.
Then at least one of the following holds.
\begin{enumerate}[label=(\roman*)]
\item The Boolean alternative: $\NE\not\subseteq\SIZE[2^n/(2n)]$.
\item $\operatorname{asize}_{\F}(U_N)>N^\kappa$ for infinitely many $N$, for the same family $U_N$.
\item For infinitely many $n$, some unsatisfiable branching program with $n$ inputs and at most $2^{\lambda n}$ vertices has no honest proof within the budget.
\end{enumerate}
\end{theorem}

\begin{proof}
Assume that (ii) and (iii) fail; we prove (i).
Since (ii) fails, the eventual bound holds with exponent $\kappa$.
Since (iii) fails, there is $n_0$ such that for every $n\ge n_0$ every unsatisfiable branching program with $n$ inputs and at most $2^{\lambda n}$ vertices has an honest proof within the budget.
Consider the following nondeterministic algorithm for unsatisfiability of branching programs with at most $2^{\lambda n}$ vertices.
For $n<n_0$ there are finitely many such programs, and their answers are hardwired.
For $n\ge n_0$ it computes the partition of \cref{app:PL:prop1}, guesses a circuit $Q$ within the source cap and proof data within the resource bound, constructs $\mathcal{R}_G(Q)$, runs $V$, and accepts if $V$ accepts.

If the algorithm accepts, then $V$ accepted, so $\mathcal{R}_G(Q)=0$ because $V$ is sound, and $G$ is unsatisfiable by \cref{app:PL:thm2}.
If $G$ is unsatisfiable and $n\ge n_0$, the honest proof within the budget gives an accepting computation.
By \cref{app:PL:prop2}, applied with $\lambda$ in place of $\rho$, the time is $O(2^{(1-\lambda)n})$; that proof uses only the caps on the guesses, not their existence.
So unsatisfiability of branching programs with at most $2^{\lambda n}$ vertices is in nondeterministic time $O(2^{(1-\lambda)n})$, and $\lambda<1/2$.
Under the eventual bound, \cref{app:PL:formulas} turns this into an algorithm for unsatisfiability of circuits of size $2^{\rho n}$ in time $O(2^{(1-\rho)n})$ for a fixed $0<\rho<1/2$, and \cref{src:19.4}(ii) gives (i).
\end{proof}

Branch (iii) quantifies over all circuits within the source cap and all proof data within the budget, so over all honest packed traces of that size and not over one chosen representation or one unfavourable cut.
If branches (i) and (ii) fail, \cref{app:PL:thm2} still provides honest traces within the source cap for all large inputs.
What is missing in that case is a proof that $V$ accepts.
So (iii) is a lower bound for the specified proof resource; it is not a lower bound on ordinary arithmetic circuits, and the three branches are not equally strong.
The statement is useful because it isolates the one completeness assertion that would remove the third branch.

We now fix the parameters of \cref{src:19.3:rem1,src:21.10:rem1}.
The field is $\F_2$, and $U_N$ is the universal family of \cref{src:19.4} for characteristic two.
Packed traces have $D=72$ native groups, with the partition of \cref{app:PL:prop1}, and the size exponent of the family is $\kappa=2$.
The verifier is that of \cref{app:PL:thm4} with degree bound $72$, slot support $k=1$ and auxiliary degree $E=4$.
For a branching program $G$ and a circuit $Q$ let $s$ be the full binary encoding length of the residual $\mathcal{R}_G(Q)$; the helper circuits of all compositions together have encoding length at most $s$.
These are the caps on the auxiliary helper circuits that \cref{src:21.10:rem1} refers to.
An honest proof within the budget for $G$ is a circuit $Q$ of size at most $T^2\log^{c_0}T$ together with helper circuits of aggregate encoding length at most $s$ on which this verifier accepts $\mathcal{R}_G(Q)$.

\begin{theorem}\label{app:PL:coherent}
With these parameters, at least one of the following holds.
\begin{enumerate}[label=(\roman*)]
\item The circuit lower bound $\NE\not\subseteq\SIZE[2^n/(2n)]$, which is close to the maximal circuit size.
\item The same family satisfies $\operatorname{asize}_{\F_2}(U_N)>N^2$ for infinitely many $N$.
\item The budget for honest proofs fails infinitely often: for infinitely many $n$ there is an unsatisfiable branching program with $n$ inputs and at most $2^{n/64}$ vertices for which no honest packed trace under the source cap $T^2\log^{c_0}T$ has a residual that the verifier accepts with slot support one, auxiliary degree four and aggregate helper encoding at most $s$.
\end{enumerate}
Equivalently, if the budget for honest proofs fails only for finitely many $n$, then (i) or (ii) holds.
\end{theorem}

\begin{proof}
We apply \cref{app:PL:thm6} with $\F=\F_2$, $D=72$, $\kappa=2$ and $\lambda=1/64$.
The verifier is a sound interface for the residual: by \cref{app:PL:thm4}(i), if it accepts, every coefficient of $\mathcal{R}_G(Q)$ at a monomial of degree at most $72$ is zero, and $\mathcal{R}_G(Q)$ is set-multilinear of degree $72$ or zero, so it is the zero polynomial.
It reads the residual and the helpers, a resource of length at most $2s$, so $\sigma=1$ and $\tau=0$; by \eqref{eq:PL:residual-size} the residual of a circuit within the source cap has encoding length $T^{2+o(1)}$.
By \cref{app:PL:cor1} with $c=1$ it costs $O\bigl((s+2)^{24}(T+2)^{12}\bigr)$, so $a=24$, $b=12$ and $\theta=60<72$ by \cref{app:PL:prop7}(i).
By \cref{app:PL:prop7}(ii), $\lambda=1/64$ lies in the range that \cref{app:PL:thm6} requires, and by \cref{app:PL:prop7}(iii) the verifier runs in time $2^{(15/16+o(1))n}$ on programs with at most $2^{n/64}$ vertices.
Branch (iii) of \cref{app:PL:thm6} is branch (iii) here, because an honest proof within the budget is exactly a circuit within the source cap and helpers with aggregate encoding at most $s$ on which the verifier accepts.
\Cref{app:PL:thm6} gives the three branches.
The equivalent form is the contrapositive of the implication proved there: if (iii) fails, then (ii) failing implies (i).
\end{proof}

By \cref{app:PL:thm4}(ii), the verifier accepts the residual with given helpers if and only if, for every composition of total degree at most $72$, the system of the residual with these helpers has a refutation with slot support one and auxiliary degree four.
So branch (iii) says that for these programs no honest trace and no helpers of aggregate size at most $s$ give such refutations.

\begin{remark}\label{app:PL:rem2}
The theorem is conditional in the sense stated in \cref{src:21.10:rem1}.
It is not the unconditional disjunction with two branches that \cite{CGGM26} derives from an identity test for all ordinary circuits of bounded degree, displayed in \cref{sec:src:21.10}.
None of the three branches is established here, and the theorem does not exhibit an explicit hard branching program independently of the lower bounds.
Its third branch concerns refutations in the specified language with the specified caps; a different helper degree, slot support or proof language changes the exponents, which must then be recomputed by \cref{app:PL:prop6}.
The theorem uses the packed residual of branching programs.
The honest data of \cref{sec:app:PL:coherent-data} belong to the direct route for circuits, with one table per gate; they are not packed proofs of the residual, and they do not remove the third branch.
As explained in \cref{sec:src:19.3}, if $\VP\ne\VNP$ holds over $\F_2$ and $U_N$ is complete for $\VNP$ over $\F_2$, branch (ii) holds and the theorem gives no information on the other branches.
\end{remark}

\subsection{Coherent honest data for the gate obligations of a circuit}\label{sec:app:PL:coherent-data}

We return to the direct route of \cref{src:19.5}, in which every gate of a Boolean circuit has its own table on $d$ balanced blocks.
The verifier checks linear relations at inputs and at NOT gates, and the two annihilations of \cref{src:19.3} at AND gates.
Hypothesis (b) of \cref{src:19.5} asks for honest descriptions of the tables with accepted proofs of their relations, and \cref{src:19.3:rem1} explains that these descriptions must fit together.
\Cref{sec:src:21.10} says what the eventual bound on $U_N$ gives for this route, and here we prove it.
Firstly, all honest gate tables have coordinates in one common list of product terms, so all linear relations are checked by comparing coordinates; we call these the coherent linear links.
Secondly, each annihilation reduces to a chain of masks by single factors of small scope, and the intermediate tables of all chains, the mask prefixes, have coordinates in one extended independent list.
Thirdly, each annihilation has small witness data supported off the diagonal of two copies of the label set.
In all three cases the honest data exist, but an economical verifier for the identities that link them to their sources is missing.
Finally we show that a checker that had to accept every honest representation would solve identity testing for set-multilinear polynomials, so a successful method must use the freedom to choose one good honest representation.
These objects are not used elsewhere in the paper.

Throughout this subsection $d\ge2$ is fixed, $n\ge d$, and the $n$ input bits are split into $d$ consecutive nonempty blocks $V_1,\dots,V_d$ of nearly equal size.
The native groups are $\Omega_j=\{0,1\}^{V_j}$, with
\[
t=\sum_{j=1}^{d}2^{\abs{V_j}}=\Theta_d(2^{n/d})
\]
native variables, and tables are functions on $\Omega=\Omega_1\times\dots\times\Omega_d=\{0,1\}^n$.
Let $J$ be the all-one table and, for $i\in[n]$, let $X_i$ be the table $\alpha\mapsto\alpha_i$.
The polynomial of $J$ is a product of $d$ linear forms, one per group, each the sum of all variables of its group.
The polynomial of $X_i$ is the same product, except that in the group that contains the bit $i$ the form sums only the labels whose bit $i$ is one.
The tables $J,X_1,\dots,X_n$ are linearly independent over every field: in a relation $c_JJ+\sum_ic_iX_i=0$, the coefficient at the all-zero assignment gives $c_J=0$, and then the coefficient at the assignment whose only nonzero bit is $i$ gives $c_i=0$.
These are extractions of coefficients and not evaluations on points of $\F^t$.

For a cutoff $h$ with $1\le h\le d$, a scoped term is a product $g_1\cdots g_m$ of syntactically set-multilinear circuits whose types $I_1,\dots,I_m$ partition $[d]$, with $\abs{I_j}\le h$; we call $I_j$ the scope of the local factor $g_j$.
The table of a local factor on the scope $I$ is a function on $\prod_{i\in I}\Omega_i$, and its value at a local label $\beta$ is obtained by one-hot substitution.
We put $k=\max(1,\ceil{3d/h})$; it is $O(1+d/h)$.

\begin{lemma}\label{app:PL:lem5}
Let $P$ be a table polynomial computed by an ordinary circuit of size $s$.
Then $P$ is a sum of at most $c_d(s+1)^{O(1+d/h)}$ scoped terms with cutoff $h$, each with at most $k$ local factors, and every local factor has a circuit of size $O_d(s)$.
The exponent constant in $O(1+d/h)$ is absolute.
\end{lemma}

\begin{proof}
Type extraction, \cref{src:5.13}, gives a syntactically set-multilinear circuit of size $O(3^ds)$ for $\pi(P)=P$.
If $h\ge d$, the circuit itself is one scoped term.
Otherwise \cref{src:5.6}, in its form for typed circuits, writes the output as a sum of $(O(3^ds)+d)^{O(d/h)}\le c_d(s+1)^{O(d/h)}$ products whose factor types partition $[d]$, with at most $3d/h$ factors of type size between $1$ and $h$, each of size $O(3^ds)d^{O(1)}=O_d(s)$.
\end{proof}

\begin{theorem}\label{app:PL:thm7}
Assume the eventual bound with exponent $\kappa\ge1$, fix a cutoff $h$, and let $\Phi$ be a Boolean circuit over AND and NOT with $n$ inputs and $M\le t$ gates.
Put $s=t^\kappa\polylog t$.
\begin{enumerate}[label=(\roman*)]
\item There is a list $T_1,\dots,T_{N_L}$ of scoped terms, linearly independent over $\F$, whose first $n+1$ entries are $J,X_1,\dots,X_n$, such that the honest table of every gate of $\Phi$, and for every AND gate with inputs of tables $B,C$ the auxiliary table of $B\wedge\neg C$, is a linear combination of the list. Here $N_L\le c_d(M+n+1)(s+1)^{O(1+k)}$, and the list together with all coordinate vectors has total encoding length
\begin{equation}\label{eq:PL:ccg}
\poly(M+n)\,(s+1)^{O(1+k)}\polylog t\ \le\ \poly(M+n)\,t^{C(1+k)\kappa}\poly_d(\log t)
\end{equation}
for an absolute constant $C$.
\item Consider the verifier that reads any list of scoped terms whose first $n+1$ entries are the literal $J,X_1,\dots,X_n$, checks the syntax of the other entries, reads one coordinate vector for every gate, and decodes the table of a gate with coordinates $(a_i)$ as $\sum_ia_iT_i$. Input gates receive the unit vectors of their $X_i$, constant gates the zero vector or the unit vector of $J$. The verifier checks every NOT gate with output $a$ and input $b$ by $a+b=e_J$ coordinatewise, every affine link of bounded arity, such as $B-A$ and $J-C$ at an AND gate, by the corresponding equality of coordinates, and the output gate by the zero vector. Every check that passes implies the identity of the decoded tables, for every list, dependent or not. On the list of (i) with the honest coordinate vectors all checks pass. The checks cost $\poly(M+n)(s+1)^{O(1+k)}t^{O(1)}$ bit operations.
\item If, in addition, a sound mechanism certifies $A\circ(J-C)=0$ and $(B-A)\circ C=0$ on the decoded tables of every AND gate, then $\Phi$ is unsatisfiable, even if the list is dependent and all coordinates were chosen by an adversary.
\end{enumerate}
\end{theorem}

The proof of (i) uses the eventual bound only to show that some list exists.
The list is chosen from the terms of the honest tables themselves, so no relation between separately given circuits has to be verified, and the verifier never tests whether the list is independent.

\begin{proof}
For (i), every gate function and every auxiliary function $B\wedge\neg C$ has a Boolean circuit of size $O(M)$, so by \cref{src:19.4}(i) its table has an ordinary circuit of size $(t+O(M))^\kappa\log^{O(1)}(t+M)$, which is $s$ up to a constant because $M\le t$.
By \cref{app:PL:lem5} each of these at most $2M$ tables is a sum of at most $c_d(s+1)^{O(1+k)}$ scoped terms; scalar factors are absorbed into the coefficients.
Let $\mathcal{U}$ be the union of all these terms together with $J,X_1,\dots,X_n$.
Every honest table lies in the span of $\mathcal{U}$, as the sum of its own terms.
Since $J,X_1,\dots,X_n$ are independent, they can be extended to a basis of this span by elements of $\mathcal{U}$, by ordinary basis extension in a finite-dimensional space.
Each honest table has a unique coordinate vector in this basis.
The number of basis elements is at most $\abs{\mathcal{U}}\le(M+n+1)c_d(s+1)^{O(1+k)}$.
Each term is described by at most $k$ local circuits of size $O_d(s)$ and their scopes, and the coordinates are $N_L$ field elements per gate, which gives the first bound in \eqref{eq:PL:ccg}.
The canonical terms, built explicitly, cost $O(nt)$, which fits because $s\ge t$.
With $s=t^\kappa\polylog t$ the second bound follows.
The basis need not be found by the verifier; it is part of the guessed data.

For (ii), decoding is linear, so equal coordinate vectors give equal decoded polynomials, whatever the list; the same holds for affine combinations of coordinate vectors.
On an independent list every table in its span has unique coordinates, so a true linear relation between honest tables holds between their coordinate vectors, and a table that is zero has the zero vector.
The syntax checks are polynomial in the encodings, and the comparisons of coordinates cost $O(MN_L)$ field operations.

For (iii), if both annihilations hold at an AND gate, then $A=A\circ C=B\circ C$ by \cref{src:19.3}, for arbitrary field values.
By induction in topological order, starting from the canonical input tables and using the checked NOT relations, every decoded gate table is the true truth table of its gate, and the decoded output, whose coordinate vector is zero, is the zero table.
\end{proof}

The verifier of (ii) never compares a separately given ordinary circuit with a guess, and the zero test of the output by its coordinate vector is complete only on an independent list.
The common list is not closed under coefficientwise products, and it cannot be in general.
A subspace of tables that contains $J$ and all $X_i$ and is closed under the coefficientwise product contains, for every assignment $\alpha$, the product of the tables $X_i$ with $\alpha_i=1$ and $J-X_i$ with $\alpha_i=0$, which is the indicator of $\alpha$.
So it has dimension $2^n=t^{d+o(1)}$, whatever the circuit sizes and the characteristic.
This is why the two annihilations remain obligations of their own.

The next lemma reduces an annihilation $P\circ G=0$, where $G$ is a sum of scoped terms, to identities that involve one local factor at a time.
For a scope $I$, a local factor $g$ on $I$ and a table polynomial $P$, define the literal mask
\begin{equation}\label{eq:PL:mask}
\mathcal{M}_g(P)=\sum_{\beta\in\prod_{i\in I}\Omega_i}g(\beta)\Bigl(\prod_{i\in I}X_{i,\beta_i}\Bigr)\,P\bigl(X_I=e_\beta\bigr),
\end{equation}
where $P(X_I=e_\beta)$ is the one-hot substitution of the label $\beta_i$ in every group $i\in I$, and $g(\beta)$ is computed by one-hot substitution in the circuit of $g$.

\begin{lemma}\label{app:PL:lem6}
\begin{enumerate}[label=(\roman*)]
\item The table of $\mathcal{M}_g(P)$ is $\alpha\mapsto g(\alpha_I)P(\alpha)$, that is, $\mathcal{M}_g(P)=P\circ(g\otimes J)$, where $g\otimes J$ is the table $g(\alpha_I)$. If $P$ and $g$ have encodings of lengths $S$ and $S_g$, then $\mathcal{M}_g(P)$ has an ordinary circuit of size $O_d\bigl((S+S_g+t)t^h\polylog(S+S_g+t)\bigr)$.
\item Let $G=\sum_vc_vT_v$ with scoped terms $T_v=g_{v,1}\cdots g_{v,k_v}$. If table polynomials $Q_{v,0}=P$ and $Q_{v,j}$ for $1\le j\le k_v$ satisfy
\begin{equation}\label{eq:PL:chain}
Q_{v,j}-\mathcal{M}_{g_{v,j}}(Q_{v,j-1})=0\quad\text{for all }v,j,\qquad \sum_vc_vQ_{v,k_v}=0,
\end{equation}
then $P\circ G=0$, for arbitrary field values of the guessed tables.
\item Conversely, if $P\circ G=0$, the true prefix tables $Q_{v,j}(\alpha)=P(\alpha)\prod_{j'\le j}g_{v,j'}(\alpha_{I_{v,j'}})$ satisfy \eqref{eq:PL:chain}.
\end{enumerate}
\end{lemma}

\begin{proof}
For (i), write $P=\sum_\alpha P(\alpha)\prod_jX_{j,\alpha_j}$.
The substitution $X_I=e_\beta$ keeps the terms with $\alpha_I=\beta$ and deletes the variables of the groups in $I$ from them; multiplying by $\prod_{i\in I}X_{i,\beta_i}$ restores these variables.
So the summand for $\beta$ is $g(\beta)\sum_{\alpha:\,\alpha_I=\beta}P(\alpha)\prod_jX_{j,\alpha_j}$, and summing over $\beta$ gives the table $g(\alpha_I)P(\alpha)$.
Every product in \eqref{eq:PL:mask} has full type, and there are at most $t^h$ summands, each a copy of the circuit of $P$ with constants substituted and a value of $g$; this gives the size.
For (ii), by (i) and induction on $j$, $Q_{v,j}(\alpha)=P(\alpha)\prod_{j'\le j}g_{v,j'}(\alpha_{I_{v,j'}})$, so $Q_{v,k_v}=P\circ T_v$ and $\sum_vc_vQ_{v,k_v}=P\circ G$.
Statement (iii) follows from (i).
\end{proof}

At an AND gate the two obligations are $P\circ G=0$ with $P=A$ and $G=J-C$, and with $P=B-A$ and $G=C$.
\Cref{app:PL:lem6} reduces each to ordinary identities of degree $d$ that involve one local factor of scope at most $h$, plus one linear identity.
This avoids a coefficientwise product of two general tables, and it avoids identities of degree $2d$.
It is a reduction, not a verifier: it does not say how to check \eqref{eq:PL:chain} economically.
The next theorem shows that, under the eventual bound, all tables of these chains have coordinates in one independent list, so that every linear part of the chains is free.

\begin{theorem}\label{app:PL:thm8}
Assume the eventual bound with exponent $\kappa\ge1$, fix a cutoff $h$, and let $\Phi$ be a Boolean circuit over AND and NOT with $M\le t$ gates.
\begin{enumerate}[label=(\roman*)]
\item The list of \cref{app:PL:thm7}, which we call the old list $L_0$, has, including all local factor circuits and all coordinate vectors of the gates, an encoding length
\begin{equation}\label{eq:PL:R0}
R_0\le(M+n+1)^{c_0}\,t^{\mu_0}\poly_d(\log t),\qquad \mu_0=C_0\kappa(1+k),
\end{equation}
for absolute constants $C_0$ and $c_0$.
\item At every AND gate, for both obligations, let $P$ and $G$ be the affine combinations of decoded tables of $L_0$ given by the obligation, and expand $G$ into the terms of $L_0$. There are $O(MR_0k)$ prefix steps in all chains of \cref{app:PL:lem6}. Every true prefix table $Q_{v,j}$ has an ordinary circuit of size
\begin{equation}\label{eq:PL:Sstar}
S_*\le C_{d,\F,\kappa}\bigl(t+(k+1)R_0\bigr)^\kappa\poly_d\bigl(\log(t+R_0)\bigr).
\end{equation}
\item There is a linearly independent list $L_1$ that extends $L_0$, keeps the coordinates of $L_0$ unchanged with zeros appended, and spans every true prefix table. Its encoding, with all coordinate vectors of the prefix tables, has length
\begin{equation}\label{eq:PL:R1}
R_1\le\poly_d(M+n+1,R_0)\,(S_*+t)^{C_1(1+k)}\poly_d(\log t)\le(M+n+1)^{\alpha_1}t^{\mu_1}\poly_d(\log t),
\end{equation}
with $\mu_1\le C_2(\mu_0+1)\kappa(1+k)=O(\kappa^2(1+k)^2)$, absolute constants $C_1,C_2$, and $\alpha_1$ depending only on $d$ and $\kappa$.
\item A verifier that reads $L_1$ checks its syntax, checks that the coordinate vectors of the original gates vanish outside the entries of $L_0$, checks all linear obligations of \cref{app:PL:thm7}, and checks the linear identity $\sum_vc_vQ_{v,k_v}=0$ of every chain by equality of coordinates in $L_1$. These checks are sound for every list and pass on the honest $L_1$. What remains are the $O(MR_0k)$ literal residuals $Q'-\mathcal{M}_g(Q)$, where $Q,Q'$ are decoded tables of $L_1$ and $g$ is a local factor of a term of $L_0$; each is an ordinary circuit of degree $d$ and size $O_d\bigl((R_1+t)t^h\polylog(R_1+t)\bigr)$.
\end{enumerate}
\end{theorem}

The prefix tables need not have values $0$ and $1$, but their values are computed by small Boolean circuits from the gate values and the local factors.
The eventual bound applies to each level set of these values, and summing the level sets with their values gives the prefix table.
The new list is chosen in the same way as the old one, by extending a basis.
The masks are taken from the old list only, so extending the list creates no new masks and the construction is not circular.

\begin{proof}
For (i), \eqref{eq:PL:ccg} with $s=t^\kappa\polylog t$ gives \eqref{eq:PL:R0}.
Every gate table can be decoded into an ordinary circuit of size $O_d(R_0\polylog R_0)$.

For (ii), the decoded tables $P$ and the terms of $G$ come from $L_0$, and $G$ has at most $R_0$ terms with at most $k$ factors, which gives $O(MR_0k)$ steps.
Fix a prefix table $Q_{v,j}$.
On an assignment $\alpha$, a Boolean circuit computes $P(\alpha)$ and the values $g_{v,j'}(\alpha_{I_{v,j'}})$ for $j'\le j$, and multiplies them in $\F$.
A local factor is evaluated by setting each of its variables to the result of an equality test between the local assignment and the label of the variable, which costs $O(\log t)$ gates per variable, and each operation of the fixed field $\F$ is a Boolean circuit of constant size.
So $Q_{v,j}(\alpha)$ has a Boolean circuit of size at most $(k+1)(R_0+t)\poly_d(\log(t+R_0))$.
For each $a\in\F$, the predicate $Q_{v,j}(\alpha)=a$ has a circuit of this size plus a constant, and \cref{src:19.4}(i), which allows Boolean size larger than $t$, gives an ordinary circuit of size $(t+(k+1)R_0)^\kappa\poly(\log)$ for its table.
The prefix table is $\sum_{a\in\F}a$ times these level tables, and there are $q$ of them; type extraction adds a factor depending only on $d$.
This proves \eqref{eq:PL:Sstar}.
No assumption $S_*\le s$, no lift to the integers and no algorithm for finding these circuits is used.

For (iii), expand every prefix circuit by \cref{app:PL:lem5} into $c_d(S_*+1)^{O(1+k)}$ scoped terms.
Extend the independent list $L_0$ to a basis of the span of $L_0$ and all these terms, using these terms.
The coordinates of the old tables do not change.
The number of prefix tables, the number of terms per table and the number of coordinates are bounded by fixed polynomials in $M+n+1$ and $R_0$ times $(S_*+t)^{C_1(1+k)}$, which gives the first bound in \eqref{eq:PL:R1}.
By \eqref{eq:PL:R0} and \eqref{eq:PL:Sstar}, $S_*+t\le(M+n+1)^{O(1)}t^{\kappa(\mu_0+1)}\poly_d(\log t)$, so $(S_*+t)^{C_1(1+k)}\le(M+n+1)^{O(1)}t^{C_1(1+k)\kappa(\mu_0+1)}\poly_d(\log t)$.
This gives $\mu_1\le C_2(\mu_0+1)\kappa(1+k)$, and with $\mu_0=C_0\kappa(1+k)$ we get $\mu_1=O(\kappa^2(1+k)^2)$.

For (iv), the equality of coordinates is sound for any list by linearity, and it holds on the honest independent list because coordinates in an independent list are unique and the true tables satisfy \eqref{eq:PL:chain} by \cref{app:PL:lem6}(iii).
Soundness of the whole chain then needs only the residual identities, by \cref{app:PL:lem6}(ii).
Each residual $Q'-\mathcal{M}_g(Q)$ uses decoded tables of $L_1$, of size $O_d(R_1\polylog R_1)$, and the literal mask of \cref{app:PL:lem6}(i), which gives its size.
Every term of such a residual, after the mask is expanded, is again a product over a partition: the scopes of the old term outside the scope of $g$, and the scope of $g$.
\end{proof}

What remains is a sound accepting-zero verifier for the literal residuals $Q'-\mathcal{M}_g(Q)$ that accepts those of some honest list $L_1$ for every unsatisfiable circuit.
A verifier that accepts every true identity of this literal form would suffice, but it is not needed.
\Cref{app:PL:thm8} does not provide such a verifier.
The next proposition states the exponent that such a verifier would give.

\begin{proposition}\label{app:PL:prop8}
Suppose that a sound verifier for the residuals of \cref{app:PL:thm8}(iv), complete on the honest residuals, costs $L^{a_d}t^{b_d}\poly_d(\log(L+t))$ on a residual of encoding length $L$, with $a_d\ge1$ and $b_d\ge0$ and with all proof data included.
Then the total charged cost of the direct route is $\poly_d(n)(M+1)^{\alpha_d}t^{\theta_d+o(1)}$, where $\alpha_d$ collects fixed powers of $M$ and
\begin{equation}\label{eq:PL:lm-theta}
\theta_d=\max\bigl\{\mu_1+O(1),\ \mu_0+a_d(\mu_1+h+O(1))+b_d\bigr\}.
\end{equation}
For instance, with $h=\ceil{d^{2/3}}$, so that $k=O(d^{1/3})$, and a verifier with $a_d=O(d^{1/4})$ and $b_d=o(d)$ at infinitely many fixed degrees, $\theta_d=O_\kappa(d^{11/12})+b_d=o(d)$ for every fixed $\kappa$, and \cref{app:PL:prop5} applies at those degrees.
\end{proposition}

\begin{proof}
Reading and checking $L_1$ costs $(M+n+1)^{O(1)}t^{\mu_1+O(1)}$.
There are $O(MR_0k)\le(M+1)^{O(1)}t^{\mu_0+o(1)}$ residuals, and each has encoding length $L\le(M+1)^{O(1)}t^{\mu_1+h+O(1)}$, so each costs $(M+1)^{O(a_d)}t^{a_d(\mu_1+h+O(1))+b_d+o(1)}$.
This gives \eqref{eq:PL:lm-theta}; the absolute terms $O(1)$ pay for the canonical data and the indexing.
In the example $\mu_0=O(\kappa d^{1/3})$ and $\mu_1=O(\kappa^2d^{2/3})$, so $a_d(\mu_1+h)=O_\kappa(d^{1/4}d^{2/3})=O_\kappa(d^{11/12})$.
\end{proof}

A verifier with $a_d=O(\sqrt d)$ cannot simply replace the one in this example, since then the bound for $a_d\mu_1$ is of order $d^{7/6}$, which exceeds $d$.
This paper provides no verifier of the required kind, and nothing here implies one.

\subsubsection{Witness data on dyadic supports off the diagonal}

A coefficientwise annihilation $f\circ g=0$ is the statement that the tensor product $f\otimes g$, a table on $\Omega\times\Omega$, vanishes on the diagonal $\{(x,x)\}$.
If a separator $c$ is one on the support of $f$ and zero on the support of $g$, then $f\otimes g$ can be written as a sum of products of tables whose supports lie on opposite sides of one local test.
Such a sum is visibly zero on the diagonal, and the identity that expresses $f\otimes g$ as this sum is an ordinary identity between polynomials in two copies of the variables.
We write $x$ and $y$ for labels in the two copies, and $P_f(X)P_g(Y)$ for the polynomial of $f\otimes g$ in two disjoint sets of native variables.
A local test is a pair of a scope $S\subseteq[d]$ and a local table $m$ on $\prod_{i\in S}\Omega_i$; the mask $\mathbf{1}[m(x_S)=a]$ depends only on the groups in $S$.

\begin{theorem}\label{app:PL:thm9}
\begin{enumerate}[label=(\roman*)]
\item Let $f,g,c$ be tables with $c=1$ on the support of $f$ and $c=0$ on the support of $g$, and let
\[
c(x)=\sum_{r=1}^{R}c_r\prod_{i=1}^{k_r}u_{r,i}\bigl(x_{S_{r,i}}\bigr),
\]
where $c_r\in\F$, the sets $S_{r,1},\dots,S_{r,k_r}$ partition $[d]$ into nonempty sets of size at most $\Delta$, and the $u_{r,i}$ are local tables. For $a,b\in\F$ put
\begin{align*}
f_{r,i,a}(x)&=f(x)\,\mathbf{1}[u_{r,i}(x_{S_{r,i}})=a]\prod_{j<i}u_{r,j}(x_{S_{r,j}}),\\
g_{r,i,b}(y)&=g(y)\,\mathbf{1}[u_{r,i}(y_{S_{r,i}})=b]\prod_{j>i}u_{r,j}(y_{S_{r,j}}).
\end{align*}
Then
\begin{equation}\label{eq:PL:dyadic}
f\otimes g=\sum_{r,i}\ \sum_{a\ne b}c_r(a-b)\,f_{r,i,a}\otimes g_{r,i,b},
\end{equation}
a sum of at most $q(q-1)Rk$ products, where $k=\max_rk_r$.
\item Let tables $f,g$ be given, and dyadic terms $h_v\otimes h'_v$ with scalars $\gamma_v$, and for every $v$ a local test $(S_v,m_v)$ with $\abs{S_v}\le\Delta$ and two values $a_v\ne b_v$. If it is certified that $h_v$ vanishes outside $\{m_v(x_{S_v})=a_v\}$ and $h'_v$ vanishes outside $\{m_v(y_{S_v})=b_v\}$, and if the ordinary identity
\begin{equation}\label{eq:PL:dyadic-check}
P_f(X)\,P_g(Y)=\sum_v\gamma_v\,P_{h_v}(X)\,P_{h'_v}(Y)
\end{equation}
holds, then $f\circ g=0$. No separator and no claim that a table takes only the values $0$ and $1$ is used.
\item Let a scoped term with scopes of size at most $\delta$ and a test $(S,m)$ with $\abs{S}\le\Delta$ and a value $a$ be given. Let $U$ be the union of the scopes that meet $S$. Replacing the factors with these scopes by one explicit local factor on $U$ with coefficients
\begin{equation}\label{eq:PL:merge}
x_U\longmapsto\mathbf{1}[m(x_S)=a]\prod_{i:\ S_i\cap S\ne\emptyset}u_i(x_{S_i})
\end{equation}
gives a scoped term whose table is the restriction $\mathbf{1}[m(x_S)=a]$ times the table of the term. Here $\abs{U}\le\min(d,\Delta\delta)$, every nonzero coefficient of the new factor satisfies the test, and the construction costs $\poly_d(S_{\mathrm{term}}+1)(t+1)^{\min(d,\Delta\delta)}\polylog t$, where $S_{\mathrm{term}}$ is the encoding length of the term.
\item Assume the eventual bound with exponent $\kappa$, and let $\Phi$ be a Boolean circuit with $M\le t$ gates. For every AND gate with tables $A=B\wedge C$, the two obligations, $f=A$, $g=J-C$ with separator $C$, and $f=B-A$, $g=C$ with separator $J-C$, have honest dyadic data as in (i), in which every $h_v$ and $h'_v$ is a sum of scoped terms normalized as in (iii). The total description of all these data, with all local masks, term circuits, scalars, merged factors and support checks, has length at most
\begin{equation}\label{eq:PL:D4}
\poly_d(M+n)\,t^{O(\kappa(1+d/\Delta)+\kappa^2(1+d/\delta)+\min(d,\Delta\delta))}\polylog t .
\end{equation}
With $\Delta=\delta=\ceil{d^{1/3}}$ this is $\poly_d(M+n)\,t^{O((\kappa^2+\kappa+1)d^{2/3})}\polylog t$.
\item The identity \eqref{eq:PL:dyadic-check} can be checked as follows. Choose subsets of the lists $\{f\}\cup\{h_v\}$ and $\{g\}\cup\{h'_v\}$; for every omitted table guess its coordinates in the chosen subset and verify the ordinary identity of degree $d$ that expresses it as this combination; this determines coordinate vectors $\varphi,\psi,\eta_v,\eta'_v$. Then check the matrix identity
\[
\varphi\,\psi^{\mathsf T}=\sum_v\gamma_v\,\eta_v\,{\eta'_v}^{\mathsf T}.
\]
These checks imply \eqref{eq:PL:dyadic-check} even if the chosen subsets are dependent, and they hold when the chosen subsets are bases. The data are polynomial in \eqref{eq:PL:D4}.
\end{enumerate}
\end{theorem}

\begin{proof}
For (i), fix labels $x,y$.
If $f(x)\ne0$ then $c(x)=1$, and if $g(y)\ne0$ then $c(y)=0$; so $f(x)g(y)=f(x)g(y)\bigl(c(x)-c(y)\bigr)$, and both sides vanish when $f(x)g(y)=0$.
For one product with $k_r$ factors we have the telescoping identity
\[
\prod_ju_j(x)-\prod_ju_j(y)=\sum_i\bigl(u_i(x)-u_i(y)\bigr)\Bigl(\prod_{j<i}u_j(x)\Bigr)\Bigl(\prod_{j>i}u_j(y)\Bigr),
\]
writing $u_j(x)$ for $u_{r,j}(x_{S_{r,j}})$.
In the summand $i$ we write $u_i(x)-u_i(y)=\sum_{a\ne b}(a-b)\mathbf{1}[u_i(x)=a]\,\mathbf{1}[u_i(y)=b]$; if $u_i(x)=u_i(y)$ all these terms vanish.
Multiplying by $f(x)g(y)$ and summing over $r$ gives \eqref{eq:PL:dyadic}, as an identity over $\F$.

For (ii), the identity \eqref{eq:PL:dyadic-check} between polynomials in disjoint variables says $f(x)g(y)=\sum_v\gamma_vh_v(x)h'_v(y)$ for all $x,y$.
On the diagonal $x=y$, if $h_v(x)\ne0$ then $m_v(x_{S_v})=a_v$, and if $h'_v(x)\ne0$ then $m_v(x_{S_v})=b_v\ne a_v$; so every summand vanishes, and $f(x)g(x)=0$.

For (iii), every group of $S$ lies in exactly one scope, so at most $\abs{S}$ scopes meet $S$, and $\abs{U}\le\Delta\delta$; also $U\subseteq[d]$.
The factors outside $U$ are unchanged and disjoint from $U$, and the coefficient of the term at $x$ is the product of the factor values, so the new table is $\mathbf{1}[m(x_S)=a]$ times the old one.
The new factor is given by its explicit table on $\prod_{i\in U}\Omega_i$, which has at most $t^{\abs{U}}$ entries, each computed by one-hot substitution in the factor circuits.
Support is checked on this explicit block, so no identity test on the whole term of degree $d$ is needed.

For (iv), at an AND gate the honest tables $f$ and $g$ take values $0$ and $1$, since $B-A$ is the table of $B\wedge\neg C$, and they and the separators have Boolean circuits of size $O(M+n)$.
In the first obligation $C=1$ on the support of $A$ and $C=0$ on the support of $J-C$; in the second $J-C=1$ on the support of $B\wedge\neg C$ and $J-C=0$ on the support of $C$.
By \cref{src:19.4}(i) and $M\le t$, these tables have ordinary circuits of size $s=t^\kappa\polylog t$.
By \cref{app:PL:lem5} with cutoff $\Delta$, the separator is a sum of $R\le c_ds^{O(1+d/\Delta)}$ scoped terms with $k=O(1+d/\Delta)$ factors; this decomposition gives the $u_{r,i}$ of (i).
Fix one auxiliary table $f_{r,i,a}$.
Its value at $x$ is computed by a Boolean circuit that computes $f(x)$, evaluates at most $k$ local factor circuits at the one-hot vectors of $x$, tests one value and multiplies in $\F$.
Each variable of a factor circuit is an equality test of $O(\log t)$ bits, and each operation of $\F$ is a Boolean circuit of constant size, so the size is at most $t^{O(\kappa)}\polylog t$, with an absolute exponent constant for fixed $d$ and $\F$.
The same holds for $g_{r,i,b}$.
By \cref{src:19.4}(i) applied to the $q$ level sets, each auxiliary table has an ordinary circuit of size $t^{O(\kappa^2)}\polylog t$.
By \cref{app:PL:lem5} with cutoff $\delta$ it is a sum of $t^{O(\kappa^2(1+d/\delta))}$ scoped terms.
The honest $f_{r,i,a}$ vanishes outside $\{u_{r,i}(x_{S_{r,i}})=a\}$, so normalizing each of its terms by (iii) with this test does not change the sum, and the same holds for $g_{r,i,b}$.
There are $q(q-1)Rk$ auxiliary pairs per obligation, two obligations per AND gate, and $M$ gates.
Multiplying the counts and the cost of (iii) gives \eqref{eq:PL:D4}.
With $\Delta=\delta=\ceil{d^{1/3}}$, the exponent is $O(\kappa d^{2/3}+\kappa^2d^{2/3}+d^{2/3})$.

For (v), write $U_1,U_2,\dots$ for the chosen tables of the first list and $V_1,V_2,\dots$ for those of the second.
If the omitted tables are the verified combinations, then $P_f(X)P_g(Y)=\sum_{i,j}\varphi_i\psi_jP_{U_i}(X)P_{V_j}(Y)$ and the right side of \eqref{eq:PL:dyadic-check} is $\sum_{i,j}\bigl(\sum_v\gamma_v\eta_{v,i}\eta'_{v,j}\bigr)P_{U_i}(X)P_{V_j}(Y)$, so the matrix identity implies \eqref{eq:PL:dyadic-check} whether or not the $U_i$ and $V_j$ are independent.
If they are bases, the products $P_{U_i}(X)P_{V_j}(Y)$ in disjoint variables are linearly independent, so a true identity \eqref{eq:PL:dyadic-check} implies the matrix identity.
\end{proof}

So the honest dyadic data are small and their supports are certified term by term, without synthesizing a coefficientwise product.
What is missing is an economical sound check of \eqref{eq:PL:dyadic-check} on these data.
It is an ordinary identity of degree $2d$ between two copies, and by (v) it reduces to linear links of degree $d$ between tables that were chosen independently.
These links cannot be replaced by free equalities of coordinates in one common list as in \cref{app:PL:thm7}, because the tables to be linked come from different charts.
If there were a sound verifier for these links, complete on the honest data, of cost $R^{a(d)}t^{b(d)}\polylog t$ on data of length $R\le\poly_d(M+n)t^{c(\kappa^2+\kappa+1)d^{2/3}}\polylog t$, the exponent of the total cost would be at most
\[
b(d)+O\bigl((a(d)+1)(\kappa^2+\kappa+1)d^{2/3}\bigr),
\]
with the power of $M$ charged as in \cref{app:PL:prop5}.
This must be less than $d$; a constant $a(d)$ and a fixed fractional saving in $b(d)$ would give an unbounded range of $\kappa$.
The eventual bound alone does not provide such a verifier.

\subsubsection{A checker that accepts every honest representation}

The constructions above use the freedom to choose the honest representation.
The last result shows that this freedom must be used.
If a verifier for one annihilation were required to accept every honest representation that consists of an independent list of literal product terms, it would decide whether a given set-multilinear circuit computes zero.
The reduction hides the polynomial to be tested in the table of one AND gate, with one private marker tag for each term and one common tag on which the whole sum appears.

\begin{theorem}\label{app:PL:thm10}
Let $p$ be a prime, $\F=\F_p$, $d$ fixed and $h$ a cutoff with $k=O(1+d/h)$.
Let an ordinary circuit of size $s$ be given that computes a set-multilinear polynomial $P$ of degree $d$ in $d$ nonempty groups, whose labels are the assignments of blocks of bits, with $t$ variables in all.
There is a deterministic construction of an enlarged system of $D=d+q$ groups with $t'$ variables, of a linearly independent list of literal product terms that contains the canonical $J$ and the tables of all input bits of the enlarged system, and of tables $A,B,C$ given by coordinates in this list, with the following properties.
\begin{enumerate}[label=(\roman*)]
\item $B=A$, the table $C$ takes only the values $0$ and $1$, and $(B-A)\circ C=0$, for every $P$.
\item $A\circ(J-C)=0$ if and only if $P=0$.
\item If $P=0$, then $A,B,C$ are the tables of an AND gate $A=B\wedge C$ whose inputs $B$ and $C$ are computed by Boolean circuits of size polynomial in the cost of the construction.
\item Every term of the list has at most $k+1$ scopes. If $s\le t^K$ for a fixed $K$, then $q=O_K(1+k)$ marker groups suffice, $t'=O_{d,K}(t+1)$, and the construction has size and time $s^{O(1+k)}(t+1)^{h+O(1)}\poly_d(\log(t+s))$.
\end{enumerate}
Consequently, a sound verifier for the annihilation $A\circ(J-C)=0$ that accepts every honest instance of this kind, with an independent literal list, at cost $(R')^{a_D}(t')^{b_D}$ on input data of length $R'$, decides whether $P=0$ in time
\begin{equation}\label{eq:PL:lm13}
s^{O((1+k)a_D)}\,t^{(h+O(1))a_D+b_D+O(1)} .
\end{equation}
\end{theorem}

\begin{proof}
Boolean product terms.
Type extraction and \cref{app:PL:lem5} write $P=\sum_ic_iT_i$ with at most $c_ds^{O(1+k)}$ scoped terms $T_i$, each with at most $k$ local factors of scope at most $h$.
For each local factor $g$ compute its table by one-hot substitution, and write $g=\sum_{a\in\F_p}a\,I_{g,a}$ with the indicator tables $I_{g,a}=\mathbf{1}[g=a]$, which are given by dense local arrays.
Expanding every term by the levels of its at most $k$ factors gives, for each choice of levels, a scalar $u\in\F_p$, the product of $c_i$ and the chosen levels, times a product of indicators.
Drop the choices with $u=0$, and replace the remaining ones by $u$ copies of the Boolean product of indicators, where $u$ is read as an integer between $1$ and $p-1$.
Drop the Boolean products that are identically zero; since the scopes are disjoint, such a product is zero exactly when one of its indicator arrays is zero, which can be read off the arrays.
This gives
\begin{equation}\label{eq:PL:boolean-terms}
P(\alpha)=\sum_{i=1}^{R}f_i(\alpha)\pmod p,
\end{equation}
where every $f_i$ is a nonzero product of local indicators over a partition with scopes of size at most $h$, and $R\le p^{k+1}c_ds^{O(1+k)}$.
Repeated products are kept as separate summands, so the sum modulo $p$ is correct, and no lift to the integers is used.
If $R=0$, then $P=0$ and there is nothing to do.

Markers.
Add $q$ marker groups, each a block of bits with $b=2^{\max(1,\floor{\log_2\max(2,t)})}=\Theta(t)$ labels, so that the markers form a Boolean cube of $q\log_2b$ bits.
Reserve two of these bits as sentinels, and use only tags, that is, marker assignments, in which both sentinel bits are one.
Choose $q=\ceil{(\log_2(R+2)+2)/\log_2b}$, so that there are at least $R+2$ such tags, and choose distinct tags $\mathrm{tag}_0,\mathrm{tag}_1,\dots,\mathrm{tag}_R,\mathrm{tag}_*$.
The all-zero assignment of the enlarged cube, and every assignment with a single bit one, have at most one sentinel bit equal to one, so they lie outside the set of tags.
Define the marker tables
\begin{equation}\label{eq:PL:markers}
S_i(z)=\mathbf{1}[z=\mathrm{tag}_0]+\mathbf{1}[z=\mathrm{tag}_i],\qquad
C_{\mathrm{mask}}(z)=\sum_{i=1}^{R}\mathbf{1}[z=\mathrm{tag}_i]+\mathbf{1}[z=\mathrm{tag}_*].
\end{equation}
Each $S_i$ is a polynomial with two monomials on the $q$ marker groups, used as one factor on these groups; $C_{\mathrm{mask}}$ has $R+1$ monomials and is extended by all-one factors on the original groups.
Put
\[
U_i(\alpha,z)=f_i(\alpha)\,S_i(z),\qquad A=B=\sum_{i=1}^{R}U_i,\qquad C(\alpha,z)=C_{\mathrm{mask}}(z).
\]
The list consists of the terms $U_1,\dots,U_R$, the term $C$, and the canonical $J$ and tables of the input bits of the enlarged cube.

Independence.
Suppose a linear combination of the list vanishes.
Outside the tags all $U_i$ and $C$ vanish; restricting to the all-zero assignment and to the assignments with one bit equal to one shows, as for \cref{app:PL:thm7}, that the coefficients of $J$ and of the tables of the input bits are zero.
At $(\alpha,\mathrm{tag}_*)$ only $C$ is nonzero, so its coefficient is zero.
At $(\alpha,\mathrm{tag}_i)$ only $U_i$ remains, with value $f_i(\alpha)$, and $f_i(\alpha)=1$ for some $\alpha$ because $f_i$ is a nonzero product of indicators; so its coefficient is zero.
This holds even when $f_i$ repeats another summand.

Values.
At $\mathrm{tag}_0$ we have $A=B=\sum_if_i(\alpha)=P(\alpha)$ and $C=0$.
At $\mathrm{tag}_i$ we have $A=B=f_i(\alpha)$ and $C=1$.
At $\mathrm{tag}_*$ we have $A=B=0$ and $C=1$, and at all other marker assignments $A=B=C=0$.
So $(B-A)\circ C=0$, and $A\circ(J-C)$ is $P(\alpha)$ times the indicator of $z=\mathrm{tag}_0$.
Different labels give different coefficients, so $A\circ(J-C)=0$ if and only if $P=0$.
This proves (i) and (ii).

For (iii), let $P=0$.
Then all values of $A$, $B$ and $C$ are $0$ or $1$, and $A=B\wedge C$ at every label.
The table $B$ is the predicate that the sum $\sum_if_i(\alpha)S_i(z)$ in $\F_p$ equals one, which is computed from local lookup circuits and additions in $\F_p$; $C$ is a membership test for the marker tags; and $A=B\wedge C$.
These Boolean circuits have size polynomial in the descriptions of the terms and arrays.
The gate can be followed by an output gate $A\wedge\neg A$ to obtain an unsatisfiable circuit.
Under the eventual bound, \cref{src:19.4}(i) for the other gates of such a circuit and the extension of the given independent list as in the proof of \cref{app:PL:thm7} give a coherent honest list for the whole circuit that keeps these coordinates.
If $P\ne0$ and $p$ is odd, the table $A$ may take other values, and a sound verifier rejects because the identity is false; for $p=2$ all values in the list are $0$ or $1$ even when $P\ne0$, so a promise that all values are $0$ or $1$, together with independence, does not remove the identity test hidden in the annihilation.

For (iv), every $U_i$ has the scopes of $f_i$ and the one marker scope.
The expansion and the indicator arrays cost $s^{O(1+k)}(t+1)^{h+O(1)}\polylog(t+s)$, the marker monomials cost $O(Rq\log b)$, and the canonical data cost $O(n't')$ with $n'=n+q\log_2b$.
If $s\le t^K$, then $\log_2(R+2)=O_K((1+k)\log t)$, so $q=O_K(1+k)$, and $t'=t+qb=O_{d,K}(t+1)$.
The marker groups can be padded to a fixed number that depends on $d$, $K$ and $h$, so that $D=d+q$ is fixed for a verifier of fixed degree; unused tags carry zero.
The input data have length $R'=s^{O(1+k)}t^{h+O(1)}$ up to logarithmic factors.
A verifier as in the last statement therefore decides $P=0$ through (ii) at cost $(R')^{a_D}(t')^{b_D}$, which is \eqref{eq:PL:lm13}.
\end{proof}

The theorem is not a lower bound on all honest representations or on all proofs.
When $P=0$, the same table $B$ can be written without the common tag, as $\sum_if_i(\alpha)\mathbf{1}[z=\mathrm{tag}_i]$, and with this list the annihilation may be trivial to verify.
So the theorem shows only that small table circuits, independence of the list and correct Boolean gates do not justify a verifier that must accept every literal representation: such a verifier would solve the identity test hidden in the two annihilations.
The existential choice of one good honest trace is a weaker requirement, and it is the requirement in the hypothesis of honest completeness of \cref{app:PL:def2} and in hypothesis (b) of \cref{src:19.5}.
With $h\approx d^{2/3}$, $k\approx d^{1/3}$, a fixed $K$, and a hypothetical verifier with $a_D=O(d^{1/4})$ and $b_D=o(D)$, the bound \eqref{eq:PL:lm13} would be an identity test with a fractional saving in the exponent under the stated polynomial cap on the size.
This is not an available algorithm.

Taken together, under the eventual bound the direct route has economical coherent linear links (\cref{app:PL:thm7}), tables of mask prefixes in one extended independent list (\cref{app:PL:thm8}), and witness data on dyadic supports off the diagonal (\cref{app:PL:thm9}).
What is still missing is a sound verifier that accepts, for some honest trace of every unsatisfiable circuit, the literal residuals of the mask chains or the linear links of the dyadic data, at a cost whose exponent stays below $d$; or another method that verifies the annihilations for some honest trace.
None of the results of this subsection gives an arithmetic or a Boolean lower bound.

\section{Elimination on a bounded crossing core: complete proofs}\label{sec:app:PM}

\Cref{src:18.2:rem1} says that the elimination of \cref{src:18.3} can be iterated over a bounded core of several crossing cuts, and that the exponent $e(m)$ of the resulting bound for $m$ atoms obeys $e(1)=1$ and $e(m)=\bigl(4^{2^m}+1\bigr)\bigl(e(m-1)+1\bigr)+m+2$.
This appendix states that argument as a theorem, \cref{app:PM:core}, and proves it.
The theorem says the following.
Let a tensor on $m$ atoms be a sum of $h$ products whose factors live on blocks of weight at most two thirds of the total, with factors of arbitrary size.
Then the tensor is also a sum of at most $(2h)^{e(m)}$ products of the same kind whose norms are bounded by a polynomial in $h$ and in the number of entries, times the norm of the tensor.
For two crossing cuts, \cref{src:18.4} already gives such a statement with much better ranks, and \cref{app:PK:slabs} improves it further.
The theorem below has the advantage that it applies to any family of cuts with a bounded number of atoms.

The difficulty is that one elimination step creates new products.
\Cref{src:18.3} replaces the huge part of one component by a skeleton of the other components, and this skeleton is assembled from slices of those components.
When three or more cuts cross, these slices are products over smaller sets of coordinates, and they have shapes that occur in none of the original components.
We therefore keep track of the shape of every product, which we call its type, and \cref{sec:app:PM:calculus} computes what one elimination step does to types.
With a suitable choice of the cut at each step, the shapes become finer at every step, and after at most $2^m$ steps every product is a product over single atoms.
Such a sum has low rank across a new cut that divides the atoms into two parts of weight at most two thirds of the total.
The components that the steps split off are bounded, but their cuts need not be balanced.
They are made balanced by a recursion on the number of atoms, and this recursion is the source of the doubly exponential growth of $e(m)$.

The appendix is organized as follows.
\Cref{sec:app:PM:notation} fixes the language of atoms, cuts, types and terms.
\Cref{sec:app:PM:free} shows that cuts which do not cross the others can be removed without any cost in rank or in norm, and defines the crossing core of a family of cuts.
\Cref{sec:app:PM:calculus} proves three lemmas on terms: the effect of one elimination step on types, the peeling of a block that consists of one atom, and a schedule of elimination steps that terminates.
\Cref{sec:app:PM:regularity} proves \cref{app:PM:core} and deduces the form of it that the verifier of \cref{src:18.2} can use.
Throughout, the scalars are the real or the complex numbers, and all statements and proofs are the same in the two cases.

\subsection{Atoms, cuts and terms}\label{sec:app:PM:notation}

In \cref{sec:src:18.2} the coordinates are divided into four cells by two crossing cuts, and the components are matrices across these cuts.
With more cuts the cells are the classes of the common refinement of the cuts, which we call atoms.
A product across one cut is then a product of a table on some atoms and a table on the other atoms.
The skeletons of \cref{src:18.3} produce products of tables on several smaller sets of atoms, and the next two definitions give names to such products.

\begin{definition}\label{app:PM:def1}
Let $\Omega$ be a finite set, whose elements we call atoms.
Every atom $\alpha$ carries a real or complex vector space $V_\alpha$ with a fixed basis, whose elements we call the points of $\alpha$, and a weight $\operatorname{wt}(\alpha)$, which is a positive integer.
\begin{enumerate}[label=(\roman*)]
\item For $X\subseteq\Omega$ we put $V_X=\bigotimes_{\alpha\in X}V_\alpha$, with the product basis, whose elements are the points of $X$.
We write $N_X=\dim V_X$ and $\operatorname{wt}(X)=\sum_{\alpha\in X}\operatorname{wt}(\alpha)$.
An element of $V_X$ is a table on the points of $X$, and we call it a tensor on $X$.
\item The norm $\norm{T}_2$ of a tensor is its Euclidean norm, and $\norm{T}_{\max}$ is the largest absolute value of an entry.
\item A cut of $X$ is a division of $X$ into two nonempty disjoint sets $A$ and $B$ with $A\cup B=X$, written $(A\mid B)$.
A tensor $T$ on $X$ is a matrix across the cut, with rows indexed by the points of $A$ and columns by the points of $B$.
The rank $\rank_{(A\mid B)}T$ is the rank of this matrix, and $\norm{T}_{\mathrm{op}}$ is its largest singular value, the cut being clear from the context.
\item For a point $p$ of $B$ the slice $T(\cdot,p)\in V_A$ is the column of this matrix with index $p$.
For a point $p'$ of $A$ the slice $T(p',\cdot)\in V_B$ is the row with index $p'$.
\item For $Y\subseteq X$, $a\in V_Y$ and a tensor $T$ on $X$, the contraction $\langle a,T\rangle_Y$ is the tensor on $X\setminus Y$ with entries
\[
\langle a,T\rangle_Y(q)=\sum_{p}\overline{a(p)}\,T(p,q),
\]
the sum over the points $p$ of $Y$, for every point $q$ of $X\setminus Y$.
If $\norm{a}_2=1$, then $\norm{\langle a,T\rangle_Y}_2\le\norm{T}_2$, by the inequality of Cauchy and Schwarz for each $q$.
\end{enumerate}
\end{definition}

In the application, $\Omega$ is a partition of the coordinate set $[n]$ of the tables on $\{0,1\}^n$, an atom $\alpha$ carries the space of tables on $\{0,1\}^\alpha$, so that $V_\alpha=(\C^2)^{\otimes\alpha}$, and its weight is the number $\abs{\alpha}$ of its coordinates.
Then $V_\Omega$ is the space of all tables on $\{0,1\}^n$, $N_\Omega=2^n$, and $\operatorname{wt}(\Omega)=n$.
A cut of $\Omega$ is a cut of the coordinates whose two sides are unions of atoms.

\begin{definition}\label{app:PM:def2}
Let $X$ be a set of atoms.
\begin{enumerate}[label=(\roman*)]
\item A type on $X$ is a partition $\tau$ of $X$ into nonempty sets, which we call its blocks.
\item A term of type $\tau$ is a tensor of the form $t=\bigotimes_{\beta\in\tau}t_\beta$ with $t_\beta\in V_\beta$, that is, a product of one table on each block.
\item A cut $(A\mid B)$ of $X$ is compatible with $\tau$, and with every term of type $\tau$, if every block of $\tau$ lies inside $A$ or inside $B$.
A term $t$ of type $\tau$ is then the product of $\bigotimes_{\beta\subseteq A}t_\beta$ and $\bigotimes_{\beta\subseteq B}t_\beta$, so $\rank_{(A\mid B)}t\le 1$.
\item The restriction of $\tau$ to $Y\subseteq X$ is the type $\tau|_Y=\{\beta\cap Y:\beta\in\tau,\ \beta\cap Y\ne\emptyset\}$ on $Y$.
\item A type is atom-level if all its blocks consist of one atom, and it is pointed at an atom $\alpha$ if $\{\alpha\}$ is one of its blocks.
\end{enumerate}
\end{definition}

For example, a product $g(u_A)\,g'(u_B)$ across a cut $(A\mid B)$ of $\Omega$ is a term of the type $\{A,B\}$, which has two blocks.
A component of rank $r$ across this cut is a sum of $r$ such terms.
A term of an atom-level type is compatible with every cut.
A sum of terms is always understood as a list of terms, and we count the terms of the list even when some of them cancel.

The verifier of \cref{src:18.2} reads products across balanced cuts.
In the language of types this is a condition on the weights of the blocks.

\begin{definition}\label{app:PM:def3}
Let $\Omega$ be a set of atoms as in \cref{app:PM:def1}, with $n=\operatorname{wt}(\Omega)$, and put $W_0=\floor{2n/3}$.
\begin{enumerate}[label=(\roman*)]
\item A type on a set $X\subseteq\Omega$ is admissible if every block has weight at most $W_0$.
The type $\{X\}$ with one block is admissible exactly when $\operatorname{wt}(X)\le W_0$.
\item A cut $(A\mid B)$ of $\Omega$ is balanced if $n/3\le\operatorname{wt}(A)\le 2n/3$ and $n/3\le\operatorname{wt}(B)\le 2n/3$.
\item Let $\Pi$ be a set of cuts of $\Omega$ and $w$ a tensor on $\Omega$.
A representation of $w$ over $\Pi$ is a sum $w=\sum_{\pi\in\Pi}F_\pi$ with $\rank_\pi F_\pi\le r_\pi$.
We call the tensors $F_\pi$ its components and $h=\sum_{\pi\in\Pi}r_\pi$ its total rank.
\item If $\Omega$ is a set of coordinates, each atom being one coordinate, and $\Pi$ is a set of cuts of $\Omega$, the atoms of $\Pi$ are the classes of the common refinement of the cuts in $\Pi$.
Two coordinates lie in the same atom of $\Pi$ if no cut of $\Pi$ separates them.
\end{enumerate}
\end{definition}

In the application the weights are the numbers of coordinates, so a balanced cut is a balanced split in the sense of \cref{sec:src:16.3}, with the coordinates as groups.
A family $\Pi$ of cuts has at most $\min(2^{\abs{\Pi}},n)$ atoms, and every cut of $\Pi$ is a cut of the set of its atoms.
Two crossing cuts have four atoms, the cells $1,2,3,4$ of \cref{src:18.4}.
The sides of a balanced cut have weight at most $2n/3$, and hence at most $W_0$, because weights are integers.
So a component of rank $r$ across a balanced cut is a sum of $r$ terms of an admissible type with two blocks.
Conversely, every term of an admissible type on $\Omega$ is a product across a balanced cut, by the first part of the next lemma.

\begin{lemma}\label{app:PM:lem1}
Let $\Omega$, $n$ and $W_0$ be as in \cref{app:PM:def3}.
\begin{enumerate}[label=(\roman*)]
\item Let $\tau$ be an admissible type on $\Omega$.
Some union $A$ of blocks of $\tau$ satisfies $\ceil{n/3}\le\operatorname{wt}(A)\le W_0$.
The cut $(A\mid\Omega\setminus A)$ is balanced, and every term $t$ of type $\tau$ is a product $g\otimes g'$ across it with $\norm{g}_2\norm{g'}_2=\norm{t}_2$.
\item Let $X\subseteq\Omega$ with $\operatorname{wt}(X)>W_0$, and suppose that every atom of $X$ has weight at most $W_0$.
Then $X$ has a cut $(A\mid X\setminus A)$ with $\operatorname{wt}(A)\le W_0$ and $\operatorname{wt}(X\setminus A)\le W_0$.
\end{enumerate}
\end{lemma}

\begin{proof}
We use two identities for integers $n\ge 1$.
Firstly, $n-\ceil{n/3}=\floor{2n/3}=W_0$, as one checks for $n$ of the forms $3k$, $3k+1$ and $3k+2$.
Secondly, $W_0\ge\ceil{n/3}$ when $n\ge 2$, by the same check.

(i) If an admissible type on $\Omega$ exists, then $W_0\ge 1$, since blocks have positive weight, and so $n\ge 2$.
List the blocks of $\tau$ in any order and let $A_j$ be the union of the first $j$ of them.
Since $\operatorname{wt}(\Omega)=n\ge\ceil{n/3}$, there is a least $j$ with $\operatorname{wt}(A_j)\ge\ceil{n/3}$.
If $\operatorname{wt}(A_j)\le W_0$, put $A=A_j$.
Otherwise $\operatorname{wt}(A_{j-1})\le\ceil{n/3}-1<n/3$ and $\operatorname{wt}(A_j)\ge W_0+1>2n/3$, so the $j$-th block $\beta_j$ has weight larger than $n/3$, hence at least $\ceil{n/3}$, and at most $W_0$ by admissibility.
In this case put $A=\beta_j$.
In both cases $\ceil{n/3}\le\operatorname{wt}(A)\le W_0$, and by the first identity also $\ceil{n/3}\le\operatorname{wt}(\Omega\setminus A)\le W_0$.
Both sides are nonempty, and their weights lie between $n/3$ and $2n/3$, so the cut is balanced.
A term $t=\bigotimes_\beta t_\beta$ of type $\tau$ is the product of $g=\bigotimes_{\beta\subseteq A}t_\beta$ and $g'=\bigotimes_{\beta\not\subseteq A}t_\beta$, and the Euclidean norm of a product of tables on disjoint sets is the product of their norms.

(ii) Every atom of $X$ has weight at least one and at most $W_0$, so $W_0\ge 1$ and $n\ge 2$.
Hence $\operatorname{wt}(X)>W_0\ge\ceil{n/3}$.
List the atoms of $X$ in any order, let $A_j$ be the set of the first $j$ of them, and let $j$ be least with $\operatorname{wt}(A_j)\ge\ceil{n/3}$.
As in (i), either $A=A_j$ or $A=\{\alpha_j\}$, with $\alpha_j$ the $j$-th atom, satisfies $\ceil{n/3}\le\operatorname{wt}(A)\le W_0$.
Then $\operatorname{wt}(X\setminus A)\le n-\ceil{n/3}=W_0$.
The set $A$ is nonempty, and $X\setminus A$ is nonempty because $\operatorname{wt}(A)\le W_0<\operatorname{wt}(X)$.
\end{proof}

\subsection{Elimination that costs nothing and the crossing core}\label{sec:app:PM:free}

Not every cut of a family makes elimination expensive.
Suppose that one side of a cut lies inside one side of every other cut.
Then we can project that side onto the column space of the component of the cut.
The projection kills this component, and since it acts inside one side of every other cut, it does not increase the ranks of the other components.
The piece that it splits off has the rank of the original component and norm at most $\norm{w}_2$.
Repeating this removes, at no cost, every cut that can be reached in this way.
What remains is the crossing core of the family, and only the core enters the bound of \cref{sec:app:PM:regularity}.
We state the projection argument with an extra family $\Pi_0$ of cuts that are carried along, because this is the form in which we apply it to the core.

\begin{proposition}\label{app:PM:prop1}
Let $\pi_1,\dots,\pi_k$ be cuts of $\Omega$ and let $\Pi_0$ be a further set of cuts of $\Omega$.
Suppose that each $\pi_j$ has a side $\sigma_j$ that is contained in one side of $\pi_l$ for every $l>j$ and in one side of every cut of $\Pi_0$.
Let
\[
w=\sum_{j\le k}F_j+\sum_{\pi\in\Pi_0}F_\pi,\qquad \rank_{\pi_j}F_j\le r_j,\qquad \rank_\pi F_\pi\le r_\pi,
\]
with components of arbitrary norm.
Then $w=\sum_{j\le k}\widetilde{F}_j+w'$, where $\rank_{\pi_j}\widetilde{F}_j\le r_j$ and $\norm{\widetilde{F}_j}_2\le\norm{w}_2$ for every $j$, and $w'=\sum_{\pi\in\Pi_0}F'_\pi$ with $\rank_\pi F'_\pi\le r_\pi$ and $\norm{w'}_2\le\norm{w}_2$.
In particular, if $\Pi_0$ is empty, then $w=\sum_{j\le k}\widetilde{F}_j$ with the same ranks as the original components and with $\norm{\widetilde{F}_j}_2\le\norm{w}_2$.
\end{proposition}

\begin{proof}
We use one fact about ranks.
Let $(A\mid B)$ be a cut and let $S\colon V_\sigma\to V_\sigma$ be a linear map on the tensors on a set $\sigma$ of atoms that lies inside $A$.
Let $S$ act on tensors on $\Omega$ through the factor $V_\sigma$, as $S\otimes 1$.
Then the matrix of $(S\otimes 1)T$ across $(A\mid B)$ is the matrix of $T$ multiplied on the left by $S\otimes 1_{V_{A\setminus\sigma}}$, so its rank is at most $\rank_{(A\mid B)}T$.
If $\sigma$ lies inside $B$, the matrix is multiplied on the right instead, with the same conclusion.

Put $w_0=w$, $F_l^{(0)}=F_l$ for $l\le k$ and $F_\pi^{(0)}=F_\pi$ for $\pi\in\Pi_0$.
For $j=1,\dots,k$ in turn, let $U_j\subseteq V_{\sigma_j}$ be the column space of $F_j^{(j-1)}$ on the side $\sigma_j$, that is, the span of its slices $F_j^{(j-1)}(\cdot,p)$ for the points $p$ of $\Omega\setminus\sigma_j$.
It has dimension at most $\rank_{\pi_j}F_j^{(j-1)}$.
Let $P_j$ be the orthogonal projection of $V_{\sigma_j}$ onto $U_j$, acting as the identity on the other atoms, and put
\[
F_l^{(j)}=(1-P_j)F_l^{(j-1)}\quad(l>j),\qquad F_\pi^{(j)}=(1-P_j)F_\pi^{(j-1)}\quad(\pi\in\Pi_0),\qquad w_j=(1-P_j)w_{j-1}.
\]
We show by induction on $j$ that $w_j=\sum_{l>j}F_l^{(j)}+\sum_{\pi\in\Pi_0}F_\pi^{(j)}$, that $\rank_{\pi_l}F_l^{(j)}\le r_l$ for $l>j$, and that $\rank_\pi F_\pi^{(j)}\le r_\pi$ for $\pi\in\Pi_0$.
For $j=0$ this is the hypothesis.
For the step, every slice of $F_j^{(j-1)}$ on the side $\sigma_j$ lies in $U_j$, so $(1-P_j)F_j^{(j-1)}=0$.
Applying $1-P_j$ to the expression for $w_{j-1}$ therefore removes the term with index $j$ and gives the expression for $w_j$.
The side $\sigma_j$ lies inside one side of $\pi_l$ for $l>j$ and inside one side of every cut of $\Pi_0$, so by the fact above $1-P_j$ does not increase the ranks of the other components across their cuts.
In particular $\rank_{\pi_j}F_j^{(j-1)}\le r_j$ at the time it is used.

Now $w_{j-1}=P_jw_{j-1}+w_j$ for every $j$, and therefore
\[
w=\sum_{j\le k}P_jw_{j-1}+w_k .
\]
Put $\widetilde{F}_j=P_jw_{j-1}$.
Its slices on the side $\sigma_j$ lie in $U_j$, so $\rank_{\pi_j}\widetilde{F}_j\le\dim U_j\le r_j$.
Each $P_j$ and each $1-P_j$ is an orthogonal projection of $V_\Omega$, so $\norm{w_j}_2\le\norm{w_{j-1}}_2$, and $\norm{\widetilde{F}_j}_2\le\norm{w_{j-1}}_2\le\norm{w}_2$.
Finally $w'=w_k=\sum_{\pi\in\Pi_0}F_\pi^{(k)}$ has components $F'_\pi=F_\pi^{(k)}$ of rank at most $r_\pi$ and norm $\norm{w_k}_2\le\norm{w}_2$.
If $\Pi_0$ is empty, $w_k$ is the empty sum, which is zero.
\end{proof}

The condition of \cref{app:PM:prop1} concerns one chosen side of each cut and the order of the cuts.
It holds for every laminar family, that is, a family of cuts with chosen sides that are pairwise nested or disjoint, if the cuts are ordered so that the sizes of the chosen sides do not decrease.
Indeed, for $j<l$ the side $\sigma_j$ either lies in $\sigma_l$ or is disjoint from it, and then it lies in the other side of $\pi_l$.
Examples are the cuts that separate a prefix from the corresponding suffix of one order of the coordinates, the cuts of a fixed hierarchical partition tree, and cuts with pairwise disjoint chosen sides.
The condition fails for two crossing cuts, since neither side of $12\mid 34$ lies inside a side of $13\mid 24$.

\begin{definition}\label{app:PM:def4}
Let $\Pi$ be a set of cuts of $\Omega$.
A cut $\pi$ of a subfamily $\Pi'\subseteq\Pi$ is deletable from $\Pi'$ if one side of $\pi$ is contained in one side of every other cut of $\Pi'$.
Starting from $\Pi$, we delete deletable cuts one at a time until no cut of the remaining family is deletable.
The remaining family is the crossing core $\operatorname{core}(\Pi)$.
We call $\Pi$ nested-eliminable if its crossing core is empty.
\end{definition}

\begin{lemma}\label{app:PM:lem2}
The crossing core does not depend on the order in which the cuts are deleted.
\end{lemma}

\begin{proof}
If $\pi$ is deletable from $\Pi'$ and $\pi\in\Pi''\subseteq\Pi'$, then $\pi$ is deletable from $\Pi''$, since the condition is required for fewer cuts.
Consider two complete runs of the deletion, which end in families $C_1$ and $C_2$.
Let $\pi_1,\dots,\pi_k$ be the cuts deleted in the first run, in this order.
Suppose that some $\pi_j$ lies in $C_2$, and take the least such $j$.
The cuts $\pi_1,\dots,\pi_{j-1}$ are not in $C_2$, so $C_2$ is contained in the family $\Pi\setminus\{\pi_1,\dots,\pi_{j-1}\}$ from which $\pi_j$ is deletable.
By the first remark $\pi_j$ is deletable from $C_2$, which contradicts the fact that the second run stopped at $C_2$.
So $C_2\subseteq C_1$, and by symmetry $C_1=C_2$.
\end{proof}

\begin{corollary}\label{app:PM:cor1}
Let $\Pi$ be a set of cuts of $\Omega$ and $w=\sum_{\pi\in\Pi}F_\pi$ with $\rank_\pi F_\pi\le r_\pi$, of arbitrary norms.
Then
\[
w=\sum_{\pi\in\Pi\setminus\operatorname{core}(\Pi)}\widetilde{F}_\pi+w',
\]
where $\rank_\pi\widetilde{F}_\pi\le r_\pi$ and $\norm{\widetilde{F}_\pi}_2\le\norm{w}_2$, and $w'=\sum_{\pi\in\operatorname{core}(\Pi)}F'_\pi$ with $\rank_\pi F'_\pi\le r_\pi$ and $\norm{w'}_2\le\norm{w}_2$.
If $\Pi$ is nested-eliminable, then $w'=0$.
\end{corollary}

\begin{proof}
Let $\pi_1,\dots,\pi_k$ be the cuts of $\Pi\setminus\operatorname{core}(\Pi)$ in the order of a complete run of the deletion, and let $\sigma_j$ be a side of $\pi_j$ that witnesses its deletability.
When $\pi_j$ is deleted, the remaining family contains $\pi_{j+1},\dots,\pi_k$ and all cuts of the core.
So $\sigma_j$ lies in one side of each of these cuts.
\Cref{app:PM:prop1}, applied with $\Pi_0=\operatorname{core}(\Pi)$, $F_j=F_{\pi_j}$ and $\widetilde{F}_{\pi_j}=\widetilde{F}_j$, gives the claim.
\end{proof}

\subsection{What an elimination step does to terms}\label{sec:app:PM:calculus}

\Cref{src:18.3} removes the huge part of one component and leaves the other components together with a skeleton built from their slices.
To repeat the step we must know what kind of tensor this skeleton is.
When the other components are sums of terms, the skeleton is again a sum of terms, and its types can be read off from the types of the other components.
This subsection computes them, states the peeling of a block that consists of one atom, and gives a choice of cuts for which repeated steps stop.

The elimination step for sums of terms reads as follows.
Let $X$ be a set of atoms and let $v=\sum_{t\in\mathcal{T}}t$ be a sum of terms on $X$, where $\mathcal{T}$ is a finite list.
Let $(A\mid B)$ be a cut of $X$.
We split the list into the terms $\mathcal{F}$ that are compatible with the cut and the remaining terms $\mathcal{H}$, and put
\[
F=\sum_{t\in\mathcal{F}}t,\qquad H=\sum_{t\in\mathcal{H}}t,\qquad \rho=\abs{\mathcal{F}},
\]
assuming $\rho\ge 1$.
Each compatible term has rank at most one across the cut, so $\rank_{(A\mid B)}F\le\rho$.
We apply \cref{src:18.3} to $v=F+H$ across $(A\mid B)$, with $r=\rho$.
It gives a skeleton $\widetilde{H}=H[:,J]\,G^{-1}H[I,:]$ of $H$, where $I$ is a set of $\rho'\le\rho$ points $p'_1,\dots,p'_{\rho'}$ of $A$, $J$ is a set of $\rho'$ points $p_1,\dots,p_{\rho'}$ of $B$, and $G=\bigl(H(p'_i,p_j)\bigr)_{i,j\le\rho'}$ is invertible; for $\rho'=0$ the skeleton is zero.
In the language of slices,
\begin{equation}\label{eq:PM:skel}
\widetilde{H}=\sum_{i,j\le\rho'}(G^{-1})_{ji}\;H(\cdot,p_j)\otimes H(p'_i,\cdot),
\end{equation}
since the entry of $H[:,J]\,G^{-1}H[I,:]$ in row $a$ and column $b$ is $\sum_{i,j}H(a,p_j)\,(G^{-1})_{ji}\,H(p'_i,b)$.
We put $\widetilde{F}=F+\widetilde{H}$.
By \cref{src:18.3}, with $N=N_X$ entries,
\begin{equation}\label{eq:PM:step}
\rank_{(A\mid B)}\widetilde{F}\le 2\rho,\qquad \norm{\widetilde{F}}_2\le(\rho+2)\sqrt{N_X}\,\norm{v}_2,\qquad \norm{v-\widetilde{F}}_2=\norm{H-\widetilde{H}}_2\le(\rho+2)\sqrt{N_X}\,\norm{v}_2 .
\end{equation}
We call the passage from $v$ to the pair $(\widetilde{F},v-\widetilde{F})$ the elimination step across $(A\mid B)$.
The tensor $\widetilde{F}$ is split off, and the step continues with $v-\widetilde{F}$.

\begin{lemma}\label{app:PM:lem3}
In the elimination step across $(A\mid B)$,
\begin{equation}\label{eq:PM:TD}
v-\widetilde{F}=H-\widetilde{H}=\sum_{t\in\mathcal{H}}t\;-\;\sum_{i,j\le\rho'}\ \sum_{t,t'\in\mathcal{H}}(G^{-1})_{ji}\;t(\cdot,p_j)\otimes t'(p'_i,\cdot).
\end{equation}
\begin{enumerate}[label=(\roman*)]
\item For a term $t$ of type $\tau$ and a point $p$ of $B$, the slice $t(\cdot,p)$ is a term on $A$ of type $\tau|_A$.
Likewise $t(p',\cdot)$ is a term on $B$ of type $\tau|_B$ for a point $p'$ of $A$.
\item For terms $t,t'\in\mathcal{H}$ of types $\tau,\tau'$, the term $t(\cdot,p_j)\otimes t'(p'_i,\cdot)$ has the type $\nu(\tau,\tau')=\tau|_A\cup\tau'|_B$.
This type is compatible with $(A\mid B)$, and each of its blocks is contained in a block of $\tau$ or in a block of $\tau'$.
\item The right side of \eqref{eq:PM:TD} is a sum of at most $\abs{\mathcal{H}}+\rho^2\abs{\mathcal{H}}^2\le 2\abs{\mathcal{T}}^4$ terms.
The tensor $\widetilde{F}$ is the sum of the terms of $\mathcal{F}$ and of the terms $(G^{-1})_{ji}\,t(\cdot,p_j)\otimes t'(p'_i,\cdot)$ with $t,t'\in\mathcal{H}$ and $i,j\le\rho'$.
These are at most $\abs{\mathcal{T}}^4$ terms, and all of them are compatible with $(A\mid B)$.
\item If all terms of $\mathcal{T}$ have admissible types, then so do all the terms in \textup{(iii)}.
\end{enumerate}
\end{lemma}

\begin{proof}
Slices are linear, so $H(\cdot,p_j)=\sum_{t\in\mathcal{H}}t(\cdot,p_j)$ and $H(p'_i,\cdot)=\sum_{t'\in\mathcal{H}}t'(p'_i,\cdot)$.
Substituting these sums into \eqref{eq:PM:skel} gives \eqref{eq:PM:TD}.

(i) The slice at a point $p$ of $B$ is the contraction with the product of the coordinate functionals of the components $p_\alpha$ of $p$, one for each atom $\alpha\in B$.
Let $t=\bigotimes_{\beta\in\tau}t_\beta$.
A factor $t_\beta$ with $\beta\subseteq A$ is not touched.
A factor with $\beta\subseteq B$ becomes the number $t_\beta(p_\beta)$, where $p_\beta$ is the part of $p$ on $\beta$.
A factor with a block that meets both sides becomes its slice $t_\beta(\cdot,p_{\beta\cap B})\in V_{\beta\cap A}$.
So the slice is a product of numbers and of one table on each set $\beta\cap A\ne\emptyset$, that is, a term of type $\tau|_A$; the numbers are absorbed into one of the tables, which exists because $A$ is nonempty.
The second claim is the same with the roles of $A$ and $B$ exchanged.

(ii) By (i) the term is the product of a term of type $\tau|_A$ on $A$ and a term of type $\tau'|_B$ on $B$.
So its type is $\tau|_A\cup\tau'|_B$, whose blocks lie inside $A$ or inside $B$, and each block $\beta\cap A$ or $\beta'\cap B$ is contained in the block $\beta$ of $\tau$ or $\beta'$ of $\tau'$.

(iii) We have $\rho'\le\rho$, and the double sum in \eqref{eq:PM:TD} has $\rho'^2\abs{\mathcal{H}}^2$ terms, which gives the first count.
Put $T=\abs{\mathcal{T}}=\rho+\abs{\mathcal{H}}$.
Since $\rho\abs{\mathcal{H}}\le T^2/4$, we have $\rho^2\abs{\mathcal{H}}^2\le T^4/16$, and therefore $\abs{\mathcal{H}}+\rho^2\abs{\mathcal{H}}^2\le T+T^4/16\le 2T^4$.
The terms of $\widetilde{F}=F+\widetilde{H}$ are listed by \eqref{eq:PM:skel} and the substitution above.
Their number is at most $\rho+\rho^2\abs{\mathcal{H}}^2$.
If $\mathcal{H}$ is empty, this is $\rho=T\le T^4$.
Otherwise $T\ge 2$, and $\rho+\rho^2\abs{\mathcal{H}}^2\le T+T^4/16\le T^4$.
The terms of $\mathcal{F}$ are compatible by definition, and the other terms by (ii).

(iv) The terms of $\mathcal{F}$ and $\mathcal{H}$ keep their types.
By (ii) every block of a new type is contained in a block of an old type, so its weight is not larger.
\end{proof}

The next lemma is the peeling of a block that consists of one atom, which \cref{src:18.2:rem1} lists among the steps of the argument.
It is the free elimination of \cref{app:PM:prop1} for a side that consists of one atom.
It costs nothing in norm, and its pieces have low rank across the cut $(\{\alpha\}\mid X\setminus\{\alpha\})$, which is balanced only when the atom $\alpha$ is heavy.
The proof of \cref{app:PM:core} below does not need it, because the schedule of \cref{app:PM:lem5} removes the blocks of several atoms directly.

\begin{lemma}\label{app:PM:lem4}
Let $v=\sum_{t\in\mathcal{T}}t$ be a sum of terms on $X$ and $\alpha\in X$, with $X\ne\{\alpha\}$.
Let $\mathcal{T}_\alpha$ be the terms of the list that are pointed at $\alpha$, let $U_\alpha\subseteq V_\alpha$ be the span of their factors on $\{\alpha\}$, of dimension $d_\alpha\le\abs{\mathcal{T}_\alpha}$, let $u_1,\dots,u_{d_\alpha}$ be an orthonormal basis of $U_\alpha$, and let $P_\alpha$ be the orthogonal projection onto $U_\alpha$, acting as the identity on the other atoms.
\begin{enumerate}[label=(\roman*)]
\item $(1-P_\alpha)v=\sum_{t\notin\mathcal{T}_\alpha}(1-P_\alpha)t$, and each $(1-P_\alpha)t$ is a term of the same type as $t$.
\item $P_\alpha v=\sum_{i\le d_\alpha}u_i\otimes\langle u_i,v\rangle_{\{\alpha\}}$ has rank at most $d_\alpha$ across $(\{\alpha\}\mid X\setminus\{\alpha\})$, $\norm{P_\alpha v}_2\le\norm{v}_2$ and $\norm{\langle u_i,v\rangle_{\{\alpha\}}}_2\le\norm{v}_2$.
Each $\langle u_i,v\rangle_{\{\alpha\}}=\sum_{t\in\mathcal{T}}\langle u_i,t\rangle_{\{\alpha\}}$ is a sum of $\abs{\mathcal{T}}$ terms on $X\setminus\{\alpha\}$, the term coming from $t$ having the type $\tau(t)|_{X\setminus\{\alpha\}}$, where $\tau(t)$ is the type of $t$.
\item Let $\alpha_1,\dots,\alpha_m$ be the atoms of $X$ in some order.
Put $v^{(0)}=v$, and for $k=1,\dots,m$ let $P_{\alpha_k}$ be formed as above from the terms of $v^{(k-1)}$ and put $v^{(k)}=(1-P_{\alpha_k})v^{(k-1)}$, written as the sum of the terms in \textup{(i)}.
Then
\[
v=\sum_{k\le m}P_{\alpha_k}v^{(k-1)}+v^{(m)},
\]
all pieces have norm at most $\norm{v}_2$, and $v^{(m)}$ is a sum of terms without blocks of one atom, each of the type of the term of $v$ from which it comes.
\end{enumerate}
\end{lemma}

\begin{proof}
(i) A term $t\in\mathcal{T}_\alpha$ is the product of its factor on $\{\alpha\}$, which lies in $U_\alpha$, and a tensor on the other atoms, so $(1-P_\alpha)t=0$.
For any other term $t$, the atom $\alpha$ lies in a block $\beta$ of its type, and $1-P_\alpha$ acts on the factor $t_\beta\in V_\beta=V_\alpha\otimes V_{\beta\setminus\{\alpha\}}$ as $(1-P_\alpha)\otimes 1$.
The result is a term with the same blocks.

(ii) We have $P_\alpha=\sum_iu_i\langle u_i,\cdot\rangle$ on $V_\alpha$, which gives the formula for $P_\alpha v$.
Its slices on the side $\{\alpha\}$ lie in $U_\alpha$, so its rank across the cut is at most $d_\alpha$.
An orthogonal projection does not increase norms, and contraction with a unit vector does not either, by \cref{app:PM:def1}.
Let $t=\bigotimes_\beta t_\beta$ have type $\tau$, and let $\beta$ be the block that contains $\alpha$.
If $\beta=\{\alpha\}$, the contraction turns $t_\beta$ into the number $\langle u_i,t_\beta\rangle$.
Otherwise it turns $t_\beta$ into $\langle u_i,t_\beta\rangle_{\{\alpha\}}\in V_{\beta\setminus\{\alpha\}}$.
The other factors are unchanged, so the result is a term of type $\tau|_{X\setminus\{\alpha\}}$.

(iii) The identity follows from $v^{(k-1)}=P_{\alpha_k}v^{(k-1)}+v^{(k)}$.
Each $P_{\alpha_k}$ and $1-P_{\alpha_k}$ is an orthogonal projection, so $\norm{v^{(k)}}_2\le\norm{v}_2$ and $\norm{P_{\alpha_k}v^{(k-1)}}_2\le\norm{v}_2$.
By (i), after step $k$ no term of the list is pointed at $\alpha_k$, and the later steps do not change the types of the terms that remain.
So no term of $v^{(m)}$ is pointed at any atom.
\end{proof}

The elimination step creates terms of new types, and an unlucky choice of cuts can create the same types again and again.
The schedule of the next lemma always eliminates across a largest block.
Blocks only become smaller, and a largest block, once used, never comes back, so the schedule stops.

\begin{lemma}\label{app:PM:lem5}
Let $\mathcal{T}$ be a finite list of terms on a set $X$ of $m$ atoms, all of whose types have at least two blocks.
Repeat the following.
Let $s_{\max}$ be the largest number of atoms of a block of the type of a term in the list.
If the list is empty or $s_{\max}=1$, stop.
Otherwise choose a block $\beta$ with $s_{\max}$ atoms of the type of a term in the list, perform the elimination step across $(\beta\mid X\setminus\beta)$, and replace the list by the list of terms on the right side of \eqref{eq:PM:TD}.
This procedure stops after at most $2^m-m-1$ steps, and then all terms in the list are atom-level, or none is left.
\end{lemma}

\begin{proof}
The step is defined.
The block $\beta$ belongs to a type with at least two blocks, so $\beta\ne X$, and $(\beta\mid X\setminus\beta)$ is a cut.
A term whose type has the block $\beta$ is compatible with this cut, so $\rho\ge 1$.
After the step all types again have at least two blocks.
The terms of $\mathcal{H}$ keep their types, and by \cref{app:PM:lem3}(ii) every new type has a block inside $\beta$ and a block inside $X\setminus\beta$.

After the step no term in the list has $\beta$ as a block.
Indeed, a term of $\mathcal{H}$ is not compatible with the cut, so one of its blocks meets both $\beta$ and $X\setminus\beta$.
A type with the block $\beta$ would have all its other blocks inside $X\setminus\beta$ and would be compatible, so $\beta$ is not a block of the type of a term of $\mathcal{H}$.
A new term has the type $\nu(\tau,\tau')$, whose blocks inside $\beta$ form $\tau|_\beta$ for the type $\tau$ of a term of $\mathcal{H}$.
If $\tau|_\beta=\{\beta\}$, then $\beta$ is contained in a block of $\tau$.
This block has at most $s_{\max}=\abs{\beta}$ atoms, so it equals $\beta$, and $\tau$ would be compatible with the cut, which is false.

No block with $s_{\max}$ atoms is created by the step.
The blocks of the new types are the sets $\beta'\cap\beta$ and $\beta'\setminus\beta$ for blocks $\beta'$ of types of terms of $\mathcal{H}$, by \cref{app:PM:lem3}(ii).
Such a set has $s_{\max}$ atoms only if it equals $\beta'$, and $\beta'$ occurs already in the list before the step, as a block of a term of $\mathcal{H}$ that stays.
Also no block of more than $s_{\max}$ atoms is created, since blocks only shrink.

Hence, while $s_{\max}$ keeps its value, the set of blocks with $s_{\max}$ atoms that occur in the list loses $\beta$ at each step and gains nothing, and $s_{\max}$ never increases.
So no set is used twice as the block $\beta$: after it is used, it does not occur as a block while $s_{\max}$ keeps its value, and after $s_{\max}$ has dropped below its size it can occur no more.
Every block used has at least two atoms, and $X$ has $2^m-m-1$ subsets with at least two elements.
This bounds the number of steps.
When the procedure stops with a nonempty list, $s_{\max}=1$, so all terms are atom-level.
\end{proof}

\subsection{Regularity for a bounded number of atoms}\label{sec:app:PM:regularity}

We now prove the bound of \cref{src:18.2:rem1}.
The statement concerns a tensor on a set $X$ of atoms that is a sum of terms with admissible types and factors of arbitrary size.
It says that the same tensor is a sum of not many more terms with admissible types and with bounded norms.
The number of terms and the norms are polynomial in the number of terms and in the number of entries, with an exponent $e(m)$ that depends only on the number $m$ of atoms of $X$ and not on their dimensions.
Since the induction passes to subsets of the atoms, the theorem is stated for every subset $X$ of a fixed set $\Omega$ of atoms; admissibility always refers to the total weight of $\Omega$.

\begin{theorem}\label{app:PM:core}
Let $\Omega$ be a set of atoms as in \cref{app:PM:def1}, of total weight $n$, put $W_0=\floor{2n/3}$, and let $X\subseteq\Omega$ be a set of $m\ge 1$ atoms.
Let $v$ be a tensor on $X$ that is a sum of $h\ge 1$ terms with admissible types, of arbitrary norms.
Then
\[
v=\sum_{i\le\Lambda}t'_i,
\]
where the $t'_i$ are terms on $X$ with admissible types and $\norm{t'_i}_2\le\kappa\norm{v}_2$ for every $i$, with
\begin{equation}\label{eq:PM:bounds}
\Lambda\le(2h)^{e(m)},\qquad \kappa\le\bigl((2h)^{e(m)}N_X\bigr)^{e(m)},
\end{equation}
where
\begin{equation}\label{eq:PM:recursion}
e(1)=1,\qquad e(m)=\bigl(4^{2^m}+1\bigr)\bigl(e(m-1)+1\bigr)+m+2\quad(m\ge 2).
\end{equation}
Moreover $e(m)\le 2^{2^{m+3}}$ for every $m\ge 1$.
The statement holds over the real and over the complex numbers.
\end{theorem}

The idea of the proof is as follows.
If the weight of $X$ is at most $W_0$, the tensor $v$ is itself one admissible term.
Otherwise we run the schedule of \cref{app:PM:lem5}.
Each step splits off a piece $\widetilde{F}_t$ of low rank across a cut $(\beta_t\mid X\setminus\beta_t)$, where $\beta_t$ is a block of an admissible type, and the norms grow by a polynomial factor at each step by \eqref{eq:PM:step}.
At the end only atom-level terms are left, and their sum has low rank across a new cut of $X$ into two parts of weight at most $W_0$.
The pieces $\widetilde{F}_t$ are bounded, but the side $X\setminus\beta_t$ may be too heavy.
In that case we write $\widetilde{F}_t$ as a short sum of products of a table on $\beta_t$ and a tensor on $X\setminus\beta_t$, and these tensors are sums of terms on fewer atoms, to which the induction applies.
The counting at the end produces the recursion \eqref{eq:PM:recursion}.

\begin{proof}
We argue by induction on $m$, and within the induction we assume the theorem for every set of fewer than $m$ atoms of $\Omega$ and every number of terms.
The function $e$ is increasing, since $e(m)>e(m-1)$ by \eqref{eq:PM:recursion}.
So the bounds \eqref{eq:PM:bounds} for fewer than $m-1$ atoms imply the same bounds with $e(m-1)$ in place of the exponent.

The light case.
Suppose $\operatorname{wt}(X)\le W_0$.
Then the type $\{X\}$ is admissible, and $v\in V_X$ is a term of this type.
We take $\Lambda=1$ and $t'_1=v$, so that $\kappa=1$, and both bounds hold because $2h\ge 2$ and $e(m)\ge 1$.
This case contains $m=1$: the $h\ge 1$ terms on one atom have the type $\{X\}$, which is therefore admissible.

From now on $m\ge 2$ and $\operatorname{wt}(X)>W_0$.
Then every admissible type on $X$ has at least two blocks.
Every atom of $X$ has weight at most $W_0$, because it lies in a block of the admissible type of any of the $h\ge 1$ terms.
We put $a=4^{2^m}$.

The schedule.
We apply \cref{app:PM:lem5} to the list of the $h$ terms of $v$.
It performs $T\le 2^m-m-1<2^m$ elimination steps.
Step $t$ uses the cut $(\beta_t\mid X\setminus\beta_t)$, starts from $v_{t-1}$, with $v_0=v$, splits off $\widetilde{F}_t$, and continues with $v_t=v_{t-1}-\widetilde{F}_t$.
Let $h_t$ be the number of terms of $v_t$, so $h_0=h$, and let $\rho_t\le h_{t-1}$ be the number of terms compatible with the cut at step $t$.
By \cref{app:PM:lem3}(iii), $h_t\le 2h_{t-1}^4$, and $\widetilde{F}_t$ is a sum of at most $h_{t-1}^4$ terms, all compatible with $(\beta_t\mid X\setminus\beta_t)$.
By induction on $t$ we get $h_t\le(2h)^{4^t}/2$: this holds for $t=0$, and $h_t\le 2\bigl((2h)^{4^{t-1}}/2\bigr)^4=(2h)^{4^t}/8$.
Consequently all the numbers $h_t$, $\rho_t$ and the numbers of terms of the $\widetilde{F}_t$ are at most
\[
h^*=(2h)^{4^T}\le(2h)^a .
\]
Since $4^T\ge 1$, also $h^*\ge 2h\ge 2$.
By \cref{app:PM:lem3}(iv) all types that occur are admissible.

Norms.
By \eqref{eq:PM:step}, at every step
\[
\norm{\widetilde{F}_t}_2\le(\rho_t+2)\sqrt{N_X}\,\norm{v_{t-1}}_2,\qquad \norm{v_t}_2\le(\rho_t+2)\sqrt{N_X}\,\norm{v_{t-1}}_2,\qquad \rank_{(\beta_t\mid X\setminus\beta_t)}\widetilde{F}_t\le 2\rho_t .
\]
Put $D=(h^*+2)\sqrt{N_X}\ge 1$.
Then $\norm{v_t}_2\le D^t\norm{v}_2$ by induction, hence $\norm{\widetilde{F}_t}_2\le D^t\norm{v}_2$, and all these norms are at most $D^T\norm{v}_2$.
Adding the relations $v_{t-1}=\widetilde{F}_t+v_t$ gives
\[
v=\sum_{t\le T}\widetilde{F}_t+v_T .
\]
We now write each piece as a sum of terms with admissible types.

The pieces $\widetilde{F}_t$.
The set $\beta_t$ is a block of an admissible type, so $\operatorname{wt}(\beta_t)\le W_0$.

Firstly, suppose that also $\operatorname{wt}(X\setminus\beta_t)\le W_0$.
A singular value decomposition of $\widetilde{F}_t$ across $(\beta_t\mid X\setminus\beta_t)$ writes it as a sum of at most $2\rho_t\le 2h^*$ products $\sigma_ix_i\otimes y_i$ with unit vectors $x_i\in V_{\beta_t}$ and $y_i\in V_{X\setminus\beta_t}$.
Each product is a term of the admissible type $\{\beta_t,X\setminus\beta_t\}$, of norm $\sigma_i\le\norm{\widetilde{F}_t}_2$.

Secondly, suppose that $\operatorname{wt}(X\setminus\beta_t)>W_0$.
Let $q\le 2\rho_t$ be the rank of $\widetilde{F}_t$ across the cut, and let $a_1,\dots,a_q$ be an orthonormal basis of its column space on the side $\beta_t$, which is spanned by the slices $\widetilde{F}_t(\cdot,p)$.
The orthogonal projection $\sum_ia_i\langle a_i,\cdot\rangle$ of $V_{\beta_t}$ onto this space fixes $\widetilde{F}_t$, so
\[
\widetilde{F}_t=\sum_{i\le q}a_i\otimes b_i,\qquad b_i=\langle a_i,\widetilde{F}_t\rangle_{\beta_t},\qquad \norm{b_i}_2\le\norm{\widetilde{F}_t}_2 .
\]
Every term $s$ of $\widetilde{F}_t$ is compatible with the cut, so $s=s_{\mathrm{in}}\otimes s_{\mathrm{out}}$, where $s_{\mathrm{in}}$ is a term on $\beta_t$ and $s_{\mathrm{out}}$ is a term on $X\setminus\beta_t$ of the type $\tau(s)|_{X\setminus\beta_t}$; here $\tau(s)$ is the type of $s$.
The blocks of this restricted type are blocks of $\tau(s)$, so it is admissible.
Hence
\[
b_i=\sum_s\langle a_i,s_{\mathrm{in}}\rangle\,s_{\mathrm{out}}
\]
is a sum of at most $h^*$ terms with admissible types on $X'=X\setminus\beta_t$.
The set $X'$ has $m-\abs{\beta_t}\le m-2$ atoms and is nonempty.
If $b_i$ is the empty sum, then $b_i=0$ and it needs no terms.
Otherwise the induction hypothesis, with the monotonicity noted at the start and with $N_{X'}\le N_X$, gives
\[
b_i=\sum_{l\le\Lambda_i}b_{il},\qquad \Lambda_i\le(2h^*)^{e(m-1)},\qquad \norm{b_{il}}_2\le\kappa'\norm{b_i}_2,\qquad \kappa'=\bigl((2h^*)^{e(m-1)}N_X\bigr)^{e(m-1)},
\]
with terms $b_{il}$ of admissible types on $X'$.
The product $a_i\otimes b_{il}$ is a term on $X$ whose type consists of the block $\beta_t$ and the blocks of the type of $b_{il}$, so it is admissible.
Its norm is $\norm{b_{il}}_2\le\kappa'\norm{\widetilde{F}_t}_2$.
So in this case $\widetilde{F}_t$ is a sum of at most $2h^*(2h^*)^{e(m-1)}$ admissible terms.

The remainder $v_T$.
By \cref{app:PM:lem5} it is a sum of at most $h^*$ atom-level terms, or it is zero.
By \cref{app:PM:lem1}(ii) the set $X$ has a cut $(A\mid X\setminus A)$ whose sides have weight at most $W_0$.
Every atom-level term is compatible with this cut, so $\rank_{(A\mid X\setminus A)}v_T\le h^*$.
A singular value decomposition across this cut writes $v_T$ as a sum of at most $h^*$ terms of the admissible type $\{A,X\setminus A\}$, each of norm at most $\norm{v_T}_2$.

Counting the terms.
We have $\kappa'\ge 1$.
In both cases a piece $\widetilde{F}_t$ gives at most $2h^*(2h^*)^{e(m-1)}=(2h^*)^{e(m-1)+1}$ terms.
Since $2\le 2h$, we have $2h^*=2(2h)^{4^T}\le(2h)^{a+1}$, and so
\[
\Lambda\le 2^m(2h)^{(a+1)(e(m-1)+1)}+h^*\le(2^m+1)(2h)^{(a+1)(e(m-1)+1)}\le 2^{m+2}(2h)^{(a+1)(e(m-1)+1)} .
\]
Finally $2^{m+2}\le(2h)^{m+2}$, which gives $\Lambda\le(2h)^{(a+1)(e(m-1)+1)+m+2}=(2h)^{e(m)}$.

Bounding the norms.
Every term produced above has norm at most $\kappa'D^T\norm{v}_2$.
Since $h^*\ge 2$, we have $h^*+2\le 2h^*\le(2h)^{a+1}$, and since $T<2^m$ and $D\ge 1$,
\[
D^T\le\bigl((2h)^{a+1}\sqrt{N_X}\bigr)^{2^m}=(2h)^{(a+1)2^m}N_X^{2^{m-1}} .
\]
Also $\kappa'\le\bigl((2h)^{(a+1)e(m-1)}N_X\bigr)^{e(m-1)}=(2h)^{(a+1)e(m-1)^2}N_X^{e(m-1)}$.
Therefore
\[
\kappa\le(2h)^{(a+1)2^m+(a+1)e(m-1)^2}\,N_X^{2^{m-1}+e(m-1)} .
\]
We compare the two exponents with $e(m)$.
From \eqref{eq:PM:recursion}, $e(m)\ge(a+1)e(m-1)+a+1\ge e(m-1)+2^{m-1}$, since $a\ge 2^{m-1}$.
Also
\[
e(m)^2\ge(a+1)^2\bigl(e(m-1)+1\bigr)^2\ge(a+1)^2e(m-1)^2+(a+1)^2\ge(a+1)e(m-1)^2+(a+1)2^m,
\]
since $a+1\ge 2^m$.
As $2h\ge 2$ and $N_X\ge 1$, this gives $\kappa\le(2h)^{e(m)^2}N_X^{e(m)}=\bigl((2h)^{e(m)}N_X\bigr)^{e(m)}$.

The size of $e(m)$.
We have $e(1)=1\le 2^{2^4}$.
For $m\ge 2$, assume $e(m-1)\le 2^{2^{m+2}}$ and write $a=4^{2^m}=2^{2^{m+1}}$.
Then
\[
e(m)\le\bigl(2^{2^{m+1}}+1\bigr)\bigl(2^{2^{m+2}}+1\bigr)+m+2=2^{3\cdot 2^{m+1}}+2^{2^{m+1}}+2^{2^{m+2}}+m+3 .
\]
The last three summands together are at most $3\cdot 2^{2^{m+2}}\le 2^{3\cdot 2^{m+1}}$, since $2^{3\cdot 2^{m+1}}=2^{2^{m+2}}\cdot 2^{2^{m+1}}$ and $2^{2^{m+1}}\ge 16$.
Hence $e(m)\le 2^{3\cdot 2^{m+1}+1}\le 2^{4\cdot 2^{m+1}}=2^{2^{m+3}}$.

The field.
Over the complex numbers, \cref{src:18.3}, singular value decompositions and orthonormal bases for the Hermitian inner product are available, and every step above is the same.
\end{proof}

The bounds are crude.
The proof uses the schedule that visibly terminates, expands every skeleton into single terms, and counts terms instead of ranks.
For every fixed $m$ the bounds are polynomial in $h$ and in $N_X$, so $\log_2\kappa$ is at most a constant depending on $m$ times $\log_2 h+\log_2 N_X$.
Only the number of atoms enters, and not their dimensions.

For $X=\Omega$ the theorem gives the form in which the verifier of \cref{src:18.2} can read the result.
Here a table on the coordinates $[n]$ is given by a representation over balanced cuts, and $\Omega$ is the set of atoms of the family of cuts, weighted by their numbers of coordinates.

\begin{corollary}\label{app:PM:cor2}
Let $\Pi$ be a set of balanced cuts of the coordinates $[n]$, with $m$ atoms, and let $w$ be a real or complex table on $\{0,1\}^n$ with a representation over $\Pi$ of total rank $h\ge 1$, with components of arbitrary norm.
Then $w$ is a sum of at most $(2h)^{e(m)}$ products $g\otimes g'$ across balanced cuts, with
\[
\norm{g}_2\,\norm{g'}_2\le\bigl((2h)^{e(m)}2^n\bigr)^{e(m)}\norm{w}_2 .
\]
\end{corollary}

\begin{proof}
Let $\Omega$ be the set of atoms of $\Pi$, weighted by their numbers of coordinates, so that $\operatorname{wt}(\Omega)=n$ and $N_\Omega=2^n$.
Every cut $\pi=(A\mid B)$ of $\Pi$ is a cut of $\Omega$, and a component of rank at most $r_\pi$ across it is a sum of $r_\pi$ terms of the type $\{A,B\}$, by a singular value decomposition.
This type is admissible, since $\operatorname{wt}(A)$ and $\operatorname{wt}(B)$ are integers of size at most $2n/3$.
So $w$ is a sum of $h$ terms with admissible types on $\Omega$.
\Cref{app:PM:core} with $X=\Omega$ writes $w$ as a sum of at most $(2h)^{e(m)}$ terms with admissible types of norm at most $\bigl((2h)^{e(m)}2^n\bigr)^{e(m)}\norm{w}_2$.
By \cref{app:PM:lem1}(i) each of them is a product $g\otimes g'$ across a balanced cut with $\norm{g}_2\norm{g'}_2$ equal to its norm.
\end{proof}

The bounded crossing core of \cref{src:18.2:rem1} enters through \cref{app:PM:cor1}.
The cuts outside the core are removed at no cost, and only the atoms of the core count.
We combine this with \cref{src:18.2}, which proves the exponent $\eta=\gamma'/84$.

\begin{corollary}\label{app:PM:cor3}
\begin{enumerate}[label=(\roman*)]
\item Let $\Pi$ be a set of balanced cuts of $[n]$ and let $w$ be a complex table on $\{0,1\}^n$ with a representation $w=\sum_{\pi\in\Pi}F_\pi$ of total rank $h\ge 1$, with components of arbitrary norm.
Suppose that the crossing core of $\Pi$ is not empty and has $m$ atoms.
Then $w=\sum_{i\le s}g_i\otimes g'_i$, a sum of products across balanced cuts, with
\[
s\le h+(2h)^{e(m)},\qquad \norm{g_i}_2=1,\qquad \norm{g'_i}_2\le\bigl((2h)^{e(m)}2^n\bigr)^{e(m)}\norm{w}_2 .
\]
If $\Pi$ is nested-eliminable, the same holds with $s\le h$ and $\norm{g'_i}_2\le\norm{w}_2$.
\item Let $\eta=\gamma'/84$ be as in \cref{src:18.2} and let $\delta>0$.
There are infinitely many yes lengths $n$ of the witness language such that every Boolean zero $w$ of $Q_n$ has the following property.
Let $\Pi$ be a set of balanced cuts of $[n]$ and let $F_\pi$, for $\pi\in\Pi$, be complex tables on $\{0,1\}^n$ with $\rank_\pi F_\pi\le r_\pi$, of arbitrary magnitudes, such that $\norm{w-\sum_\pi F_\pi}_\infty\le 2^{-3n}$.
Put $h=\sum_\pi r_\pi\ge 1$.
If the crossing core of $\Pi$ is not empty and has $m$ atoms, then
\begin{equation}\label{eq:PM:Rplus}
\bigl(2h+2(2h)^{e(m)}\bigr)^4\bigl(e(m)^2\log_2(2h)+e(m)n+n/2+2\bigr)>2^{(\eta-\delta)n},
\end{equation}
and in particular $\bigl(4h+2(4h)^{e(m)}\bigr)^4\bigl(e(m)^2(\log_2(4h)+n)+n+3\bigr)>2^{(\eta-\delta)n}$.
If $\Pi$ is nested-eliminable, then $(2h)^4(n/2+2)>2^{(\eta-\delta)n}$.
\item Consequently, at all sufficiently large lengths among those of \textup{(ii)}, every representation as in \textup{(ii)} of a nested-eliminable family has $h>2^{(\eta/4-\delta)n}$.
For every fixed $m$, at all sufficiently large lengths among those of \textup{(ii)}, every representation as in \textup{(ii)} whose crossing core has $m$ atoms has $h>2^{(\eta/(4e(m))-\delta)n}$.
\end{enumerate}
\end{corollary}

\begin{proof}
(i) By \cref{app:PM:cor1}, $w=\sum_{\pi\notin\operatorname{core}(\Pi)}\widetilde{F}_\pi+w'$ with $\rank_\pi\widetilde{F}_\pi\le r_\pi$ and $\norm{\widetilde{F}_\pi}_2\le\norm{w}_2$, and $w'=\sum_{\pi\in\operatorname{core}(\Pi)}F'_\pi$ with $\rank_\pi F'_\pi\le r_\pi$ and $\norm{w'}_2\le\norm{w}_2$.
A singular value decomposition writes each $\widetilde{F}_\pi$ as a sum of at most $r_\pi$ products $x\otimes\sigma y$ across $\pi$ with unit vectors $x,y$ and $\sigma\le\norm{\widetilde{F}_\pi}_2\le\norm{w}_2$.
These are at most $h$ products of the required kind.
If the core is empty, $w'=0$ and we are done.
Otherwise let $h'=\sum_{\pi\in\operatorname{core}(\Pi)}r_\pi\le h$.
If $h'=0$, then $w'=0$.
If $h'\ge 1$, \cref{app:PM:cor2}, applied to the cuts of the core, which are balanced and have $m$ atoms, writes $w'$ as a sum of at most $(2h')^{e(m)}\le(2h)^{e(m)}$ products $g\otimes g'$ across balanced cuts with $\norm{g}_2\norm{g'}_2\le\bigl((2h)^{e(m)}2^n\bigr)^{e(m)}\norm{w}_2$.
We drop the products that are zero and rescale the others so that $\norm{g}_2=1$.

(ii) Let $n$ be one of the infinitely many yes lengths that \cref{src:18.2} gives for the slack $\delta$, and let $w$ be a Boolean zero of $Q_n$.
Put $w'=\sum_\pi F_\pi$.
Since $\norm{w}_\infty\le 1$, we have $\norm{w'}_\infty\le 1+2^{-3n}\le 2$ and $\norm{w'}_2\le 2\cdot 2^{n/2}$.
Apply (i) to $w'$, whose representation has total rank $h$.
In the first case, $w'$ is a sum of $s\le h+(2h)^{e(m)}$ complex products $g_i\otimes g'_i$ across balanced cuts.
The entries of $g_i$ have absolute value at most $\norm{g_i}_2=1$, and the entries of $g'_i$ at most
\[
\norm{g'_i}_2\le\bigl((2h)^{e(m)}2^n\bigr)^{e(m)}2^{n/2+1}=2^\lambda,\qquad \lambda=e(m)^2\log_2(2h)+e(m)n+n/2+1\ge 1 .
\]
This sum equals $w'$, so it approximates $w$ to entrywise error $2^{-3n}$.
By \cref{src:18.2} for complex products, $(2s)^4(\lambda+1)>2^{(\eta-\delta)n}$, and $2s\le 2h+2(2h)^{e(m)}$ gives \eqref{eq:PM:Rplus}.
The second inequality follows because $2h\le 4h$ and $e(m)^2\log_2(2h)+e(m)n+n/2+2\le e(m)^2(\log_2(4h)+n)+n+3$.
In the nested-eliminable case $s\le h$ and the entries are bounded by $2^{n/2+1}$, so $\lambda=n/2+1$ and $(2h)^4(n/2+2)>2^{(\eta-\delta)n}$.

(iii) Suppose that $h\le 2^{(\eta/(4e(m))-\delta)n}$ in the first case of (ii).
Since $2h\le(2h)^{e(m)}$, the first factor of \eqref{eq:PM:Rplus} is at most $\bigl(4(2h)^{e(m)}\bigr)^4\le 4^4\,2^{4e(m)}\,2^{(\eta-4e(m)\delta)n}$, and the second factor is at most $c_mn$ for a constant $c_m$ that depends only on $m$.
So the left side of \eqref{eq:PM:Rplus} is at most $4^4\,2^{4e(m)}c_mn\,2^{(\eta-4e(m)\delta)n}$, which is smaller than $2^{(\eta-\delta)n}$ once $n$ is large, because $4e(m)>1$.
This contradicts (ii) at all sufficiently large lengths.
The nested-eliminable case is the same computation with $(2h)^4(n/2+2)\le 16\,(n/2+2)\,2^{(\eta-4\delta)n}$.
\end{proof}

\begin{remark}\label{app:PM:rem1}
\Cref{app:PM:core} and \cref{app:PM:cor3} are the precise form of the first paragraph of \cref{src:18.2:rem1}.
The argument eliminates across blocks of the types that occur, restricts the cofactors to fewer atoms, and introduces a new balanced cut for the atom-level remainder.
For a fixed number of atoms of the crossing core the resulting lower bound on the total rank is exponential in $n$, with the exponent $\eta/(4e(m))$.
Since $e(m)$ grows doubly exponentially in $m$, this exponent is useful only while the core has very few atoms.
The bound $e(m)\le 2^{2^{m+3}}$ makes the exponent of \cref{app:PM:cor3}(iii) at least $\eta 2^{-2^{m+3}}/4$, so the statement says something about families whose core has at most about $\log_2\log_2 n$ atoms.
A family of cuts obtained from a general circuit may have up to $n$ atoms, and then \cref{app:PM:cor3} gives nothing.
There are three sources of the growth.
Firstly, each elimination step is quadratic in what remains, since the skeleton is bilinear in the other components, and absorbing everything that has become compatible with the cut multiplies ranks.
Secondly, the schedule makes at least one step for each cut of the core, and after $T$ steps the number of terms can be $h^{4^T}$.
Thirdly, the pieces across unbalanced cuts are bounded but cannot be read by the verifier, and making them admissible costs a recursion over the atoms.
\end{remark}

\end{document}